\pdfoutput=1

\documentclass[pdflatex,sn-basic]{sn-jnl}%

\usepackage[T1]{fontenc}
\usepackage[utf8]{inputenc}
\usepackage[english]{babel}

\usepackage{amsmath,amssymb,amsfonts,bbm}
\usepackage{upquote}
\usepackage{algorithmic}
\usepackage{graphicx}
\usepackage{textcomp}
\usepackage{xcolor}
\def\BibTeX{{\rm B\kern-.05em{\sc i\kern-.025em b}\kern-.08em
    T\kern-.1667em\lower.7ex\hbox{E}\kern-.125emX}}

\makeatletter \@namedef{ver@breakurl.sty}{}\makeatother

\usepackage{multirow}
\usepackage{microtype}
\usepackage{csquotes}
\usepackage{comment}

\usepackage{tikz}
\usepackage{tikzscale}
\usetikzlibrary{automata, positioning, arrows, calc, shapes.geometric}

\usepackage{preamble/tikz-uml}

\usepackage{hyperref}

\definecolor{mygreen}{rgb}{0,0.6,0}
\definecolor{mygray}{rgb}{0.5,0.5,0.5}
\definecolor{mymauve}{rgb}{0.58,0,0.82}

\usepackage{listings}

\usepackage{preamble/isabelle}
\usepackage{preamble/isabellesym}
\usepackage{preamble/isabelletags}
\newcommand{\SNIPTEXT}[1]{} %
\newcommand{\SNIP}[2]{\expandafter\def\csname snippet--#1\endcsname{#2}}

\SNIP{section:25a015-0}{%
\setisabellecontext{Example{\isacharunderscore}{\kern0pt}One}%
\isadelimdocument
\endisadelimdocument
\isatagdocument
Example One\isamarkuptrue%
\endisatagdocument
\isadelimdocument
\endisadelimdocument
}%
\SNIP{theory:Example-One-0}{%
\setisabellecontext{Example{\isacharunderscore}{\kern0pt}One}%
\isadelimtheory
\endisadelimtheory
\isatagtheory
\isakeywordONE{theory}\isamarkupfalse%
\ Example{\isacharunderscore}{\kern0pt}One%
\endisatagtheory
\isanewline}%
\SNIP{theory:Example-One-1}{%
\isatagtheory
\ \ \isakeywordTWO{imports}\ Car{\isacharunderscore}{\kern0pt}Identity\ Latex%
\endisatagtheory
\isanewline}%
\SNIP{theory:Example-One-2}{%
\isatagtheory
\isakeywordTWO{begin}\endisatagtheory
\isadelimtheory
\endisadelimtheory
}%
\SNIP{subsection:c0d5a8-0}{%
\setisabellecontext{Example{\isacharunderscore}{\kern0pt}One}%
\isadelimdocument
\endisadelimdocument
\isatagdocument
Consistency Notion: The meaning of the {\isasymsim} operator\isamarkuptrue%
\endisatagdocument
\isadelimdocument
\endisadelimdocument
}%
\SNIP{text:8a14e5-0}{%
\setisabellecontext{Example{\isacharunderscore}{\kern0pt}One}%
For now squiggle will just identify some arbitrarily-chosen pairs
  backing for this?\isamarkuptrue%
}%
\SNIP{definition:correspondencescar-0}{%
\setisabellecontext{Example{\isacharunderscore}{\kern0pt}One}%
\isakeywordONE{definition}\isamarkupfalse%
\ correspondences\isactrlsub c\isactrlsub a\isactrlsub r\ {\isacharcolon}{\kern0pt}{\isacharcolon}{\kern0pt}\ {\isachardoublequoteopen}{\isacharparenleft}{\kern0pt}{\isasymT}\isactrlsub C\isactrlsub a\isactrlsub r\isactrlsub {\isadigit{1}}\ {\isasymtimes}\ {\isasymT}\isactrlsub C\isactrlsub a\isactrlsub r\isactrlsub {\isadigit{2}}{\isacharparenright}{\kern0pt}\ set{\isachardoublequoteclose}\ {\isacharparenleft}{\kern0pt}{\isachardoublequoteopen}{\isasymsim}\isactrlsub c\isactrlsub a\isactrlsub r{\isachardoublequoteclose}\ {\isadigit{1}}{\isadigit{0}}{\isadigit{0}}{\isacharparenright}{\kern0pt}\ \isakeywordTWO{where}\isanewline}%
\SNIP{definition:correspondencescar-1}{%
\ \ {\isachardoublequoteopen}{\isasymsim}\isactrlsub c\isactrlsub a\isactrlsub r\ {\isasymequiv}\ {\isacharbraceleft}{\kern0pt}{\isacharparenleft}{\kern0pt}car{\isadigit{1}}\isactrlsub {\isadigit{1}}{\isacharcomma}{\kern0pt}\ car{\isadigit{2}}\isactrlsub {\isadigit{1}}{\isacharparenright}{\kern0pt}{\isacharcomma}{\kern0pt}\ {\isacharparenleft}{\kern0pt}car{\isadigit{1}}\isactrlsub {\isadigit{2}}{\isacharcomma}{\kern0pt}\ car{\isadigit{2}}\isactrlsub {\isadigit{2}}{\isacharparenright}{\kern0pt}{\isacharbraceright}{\kern0pt}{\isachardoublequoteclose}}%
\SNIP{consts:squiggle-0}{%
\setisabellecontext{Example{\isacharunderscore}{\kern0pt}One}%
\isakeywordONE{consts}\isamarkupfalse%
\ squiggle\ {\isacharcolon}{\kern0pt}{\isacharcolon}{\kern0pt}\ {\isachardoublequoteopen}{\isacharbrackleft}{\kern0pt}{\isacharparenleft}{\kern0pt}{\isasymAA}{\isacharcomma}{\kern0pt}\ {\isacharprime}{\kern0pt}{\isasymalpha}\ option\ option{\isacharparenright}{\kern0pt}\ val{\isacharcomma}{\kern0pt}{\isacharparenleft}{\kern0pt}{\isasymAA}{\isacharcomma}{\kern0pt}\ {\isacharprime}{\kern0pt}{\isasymbeta}\ option\ option{\isacharparenright}{\kern0pt}\ val{\isacharbrackright}{\kern0pt}\ {\isasymRightarrow}\ Boolean{\isachardoublequoteclose}\isanewline}%
\SNIP{consts:squiggle-1}{%
\ \ \ \ \ \ \ \ {\isacharparenleft}{\kern0pt}\isakeywordTWO{infixl}\ {\isachardoublequoteopen}{\isasymsim}{\isachardoublequoteclose}\ {\isadigit{1}}{\isadigit{0}}{\isadigit{0}}{\isacharparenright}{\kern0pt}}%
\SNIP{definition:coextcar-0}{%
\setisabellecontext{Example{\isacharunderscore}{\kern0pt}One}%
\isakeywordONE{definition}\isamarkupfalse%
\ coext\isactrlsub c\isactrlsub a\isactrlsub r\ {\isacharcolon}{\kern0pt}{\isacharcolon}{\kern0pt}\ {\isachardoublequoteopen}{\isacharbrackleft}{\kern0pt}Car{\isadigit{1}}{\isacharcomma}{\kern0pt}\ Car{\isadigit{2}}{\isacharbrackright}{\kern0pt}\ {\isasymRightarrow}\ Boolean{\isachardoublequoteclose}\ \ {\isacharparenleft}{\kern0pt}\isakeywordTWO{infixl}\ {\isachardoublequoteopen}{\isasymsim}\isactrlsub c\isactrlsub a\isactrlsub r{\isachardoublequoteclose}\ {\isadigit{1}}{\isadigit{0}}{\isadigit{0}}{\isacharparenright}{\kern0pt}\ \isakeywordTWO{where}\isanewline}%
\SNIP{definition:coextcar-1}{%
\ \ {\isacharbrackleft}{\kern0pt}code{\isacharunderscore}{\kern0pt}unfold{\isacharbrackright}{\kern0pt}{\isacharcolon}{\kern0pt}\ {\isachardoublequoteopen}a\ {\isasymsim}\isactrlsub c\isactrlsub a\isactrlsub r\ b\ {\isasymequiv}\isanewline}%
\SNIP{definition:coextcar-2}{%
\ \ \ \ \ \ {\isacharparenleft}{\kern0pt}{\isasymlambda}\ {\isasymtau}\ {\isacharcolon}{\kern0pt}{\isacharcolon}{\kern0pt}\ {\isasymAA}\ st{\isachardot}{\kern0pt}\ {\isasymlfloor}{\isasymlfloor}\ {\isacharparenleft}{\kern0pt}{\isasymlceil}{\isasymlceil}a\ {\isasymtau}{\isasymrceil}{\isasymrceil}{\isacharcomma}{\kern0pt}\ {\isasymlceil}{\isasymlceil}b\ {\isasymtau}{\isasymrceil}{\isasymrceil}{\isacharparenright}{\kern0pt}\ {\isasymin}\ correspondences\isactrlsub c\isactrlsub a\isactrlsub r\ {\isasymrfloor}{\isasymrfloor}{\isacharparenright}{\kern0pt}{\isachardoublequoteclose}}%
\SNIP{overloading:squiggle-0}{%
\setisabellecontext{Example{\isacharunderscore}{\kern0pt}One}%
\isakeywordONE{overloading}\isamarkupfalse%
\ squiggle\ {\isasymequiv}\ {\isachardoublequoteopen}squiggle\ {\isacharcolon}{\kern0pt}{\isacharcolon}{\kern0pt}\ {\isacharbrackleft}{\kern0pt}Car{\isadigit{1}}{\isacharcomma}{\kern0pt}\ Car{\isadigit{2}}{\isacharbrackright}{\kern0pt}\ {\isasymRightarrow}\ Boolean{\isachardoublequoteclose}\isanewline}%
\SNIP{overloading:squiggle-1}{%
\isakeywordTWO{begin}}%
\SNIP{definition:squigglecar-0}{%
\setisabellecontext{Example{\isacharunderscore}{\kern0pt}One}%
\isakeywordONE{definition}\isamarkupfalse%
\ squiggle\isactrlsub c\isactrlsub a\isactrlsub r{\isacharbrackleft}{\kern0pt}code{\isacharunderscore}{\kern0pt}unfold{\isacharbrackright}{\kern0pt}{\isacharcolon}{\kern0pt}\ {\isachardoublequoteopen}{\isacharparenleft}{\kern0pt}a{\isacharcolon}{\kern0pt}{\isacharcolon}{\kern0pt}Car{\isadigit{1}}{\isacharparenright}{\kern0pt}\ {\isasymsim}\ {\isacharparenleft}{\kern0pt}b{\isacharcolon}{\kern0pt}{\isacharcolon}{\kern0pt}Car{\isadigit{2}}{\isacharparenright}{\kern0pt}\ {\isasymequiv}\isanewline}%
\SNIP{definition:squigglecar-1}{%
\ \ \ \ \ \ {\isacharparenleft}{\kern0pt}{\isasymlambda}\ {\isasymtau}\ {\isacharcolon}{\kern0pt}{\isacharcolon}{\kern0pt}\ {\isasymAA}\ st{\isachardot}{\kern0pt}\ {\isasymlfloor}{\isasymlfloor}\ {\isacharparenleft}{\kern0pt}{\isasymlceil}{\isasymlceil}a\ {\isasymtau}{\isasymrceil}{\isasymrceil}{\isacharcomma}{\kern0pt}\ {\isasymlceil}{\isasymlceil}b\ {\isasymtau}{\isasymrceil}{\isasymrceil}{\isacharparenright}{\kern0pt}\ {\isasymin}\ {\isasymsim}\isactrlsub c\isactrlsub a\isactrlsub r\ {\isasymrfloor}{\isasymrfloor}{\isacharparenright}{\kern0pt}{\isachardoublequoteclose}}%
\SNIP{end:effc09-0}{%
\setisabellecontext{Example{\isacharunderscore}{\kern0pt}One}%
\isakeywordTWO{end}\isamarkupfalse%
}%
\SNIP{text:198955-0}{%
\setisabellecontext{Example{\isacharunderscore}{\kern0pt}One}%
Co-extension behaves as expected\isamarkuptrue%
}%
\SNIP{Assert:9aeb10-0}{%
\setisabellecontext{Example{\isacharunderscore}{\kern0pt}One}%
\isakeywordONE{Assert}\isamarkupfalse%
\ {\isachardoublequoteopen}{\isasymAnd}\ {\isasymsigma}{\isacharprime}{\kern0pt}{\isacharcolon}{\kern0pt}{\isacharcolon}{\kern0pt}\ {\isasymAA}\ state{\isachardot}{\kern0pt}\ {\isacharparenleft}{\kern0pt}{\isasymsigma}{\isacharprime}{\kern0pt}{\isacharcomma}{\kern0pt}\ {\isasymsigma}{\isacharparenright}{\kern0pt}\ {\isasymTurnstile}\ x\isactrlsub c\isactrlsub a\isactrlsub r\isactrlsub {\isadigit{1}}\isactrlsub {\isacharunderscore}{\kern0pt}\isactrlsub {\isadigit{1}}\ {\isasymsim}\ x\isactrlsub c\isactrlsub a\isactrlsub r\isactrlsub {\isadigit{2}}\isactrlsub {\isacharunderscore}{\kern0pt}\isactrlsub {\isadigit{1}}{\isachardoublequoteclose}}%
\SNIP{Assert:5815f0-0}{%
\setisabellecontext{Example{\isacharunderscore}{\kern0pt}One}%
\isakeywordONE{Assert}\isamarkupfalse%
\ {\isachardoublequoteopen}{\isasymAnd}\ {\isasymsigma}{\isacharprime}{\kern0pt}{\isacharcolon}{\kern0pt}{\isacharcolon}{\kern0pt}\ {\isasymAA}\ state{\isachardot}{\kern0pt}\ {\isacharparenleft}{\kern0pt}{\isasymsigma}{\isacharcomma}{\kern0pt}\ {\isasymsigma}{\isacharprime}{\kern0pt}{\isacharparenright}{\kern0pt}\ {\isasymTurnstile}\ x\isactrlsub c\isactrlsub a\isactrlsub r\isactrlsub {\isadigit{1}}\isactrlsub {\isacharunderscore}{\kern0pt}\isactrlsub {\isadigit{1}}\ {\isasymsim}\ x\isactrlsub c\isactrlsub a\isactrlsub r\isactrlsub {\isadigit{2}}\isactrlsub {\isacharunderscore}{\kern0pt}\isactrlsub {\isadigit{1}}{\isachardoublequoteclose}}%
\SNIP{Assert:0d7d42-0}{%
\setisabellecontext{Example{\isacharunderscore}{\kern0pt}One}%
\isakeywordONE{Assert}\isamarkupfalse%
\ {\isachardoublequoteopen}{\isasymAnd}\ {\isasymsigma}{\isacharprime}{\kern0pt}{\isacharcolon}{\kern0pt}{\isacharcolon}{\kern0pt}\ {\isasymAA}\ state{\isachardot}{\kern0pt}\ {\isacharparenleft}{\kern0pt}{\isasymsigma}{\isacharprime}{\kern0pt}{\isacharcomma}{\kern0pt}\ {\isasymsigma}{\isacharparenright}{\kern0pt}\ {\isasymTurnstile}\ x\isactrlsub c\isactrlsub a\isactrlsub r\isactrlsub {\isadigit{1}}\isactrlsub {\isacharunderscore}{\kern0pt}\isactrlsub {\isadigit{2}}\ {\isasymsim}\ x\isactrlsub c\isactrlsub a\isactrlsub r\isactrlsub {\isadigit{2}}\isactrlsub {\isacharunderscore}{\kern0pt}\isactrlsub {\isadigit{2}}{\isachardoublequoteclose}}%
\SNIP{Assert:4a4be0-0}{%
\setisabellecontext{Example{\isacharunderscore}{\kern0pt}One}%
\isakeywordONE{Assert}\isamarkupfalse%
\ {\isachardoublequoteopen}{\isasymAnd}\ {\isasymsigma}{\isacharprime}{\kern0pt}{\isacharcolon}{\kern0pt}{\isacharcolon}{\kern0pt}\ {\isasymAA}\ state{\isachardot}{\kern0pt}\ {\isacharparenleft}{\kern0pt}{\isasymsigma}{\isacharcomma}{\kern0pt}\ {\isasymsigma}{\isacharprime}{\kern0pt}{\isacharparenright}{\kern0pt}\ {\isasymTurnstile}\ x\isactrlsub c\isactrlsub a\isactrlsub r\isactrlsub {\isadigit{1}}\isactrlsub {\isacharunderscore}{\kern0pt}\isactrlsub {\isadigit{2}}\ {\isasymsim}\ x\isactrlsub c\isactrlsub a\isactrlsub r\isactrlsub {\isadigit{2}}\isactrlsub {\isacharunderscore}{\kern0pt}\isactrlsub {\isadigit{2}}{\isachardoublequoteclose}}%
\SNIP{Assert:2919e6-0}{%
\setisabellecontext{Example{\isacharunderscore}{\kern0pt}One}%
\isakeywordONE{Assert}\isamarkupfalse%
\ {\isachardoublequoteopen}{\isasymAnd}\ {\isasymsigma}{\isacharprime}{\kern0pt}{\isacharcolon}{\kern0pt}{\isacharcolon}{\kern0pt}\ {\isasymAA}\ state{\isachardot}{\kern0pt}\ {\isacharparenleft}{\kern0pt}{\isasymsigma}{\isacharprime}{\kern0pt}{\isacharcomma}{\kern0pt}\ {\isasymsigma}{\isacharparenright}{\kern0pt}\ {\isasymTurnstile}\ not\ {\isacharparenleft}{\kern0pt}x\isactrlsub c\isactrlsub a\isactrlsub r\isactrlsub {\isadigit{1}}\isactrlsub {\isacharunderscore}{\kern0pt}\isactrlsub {\isadigit{1}}\ {\isasymsim}\ x\isactrlsub c\isactrlsub a\isactrlsub r\isactrlsub {\isadigit{2}}\isactrlsub {\isacharunderscore}{\kern0pt}\isactrlsub {\isadigit{2}}{\isacharparenright}{\kern0pt}{\isachardoublequoteclose}}%
\SNIP{Assert:943334-0}{%
\setisabellecontext{Example{\isacharunderscore}{\kern0pt}One}%
\isakeywordONE{Assert}\isamarkupfalse%
\ {\isachardoublequoteopen}{\isasymAnd}\ {\isasymsigma}{\isacharprime}{\kern0pt}{\isacharcolon}{\kern0pt}{\isacharcolon}{\kern0pt}\ {\isasymAA}\ state{\isachardot}{\kern0pt}\ {\isacharparenleft}{\kern0pt}{\isasymsigma}{\isacharcomma}{\kern0pt}\ {\isasymsigma}{\isacharprime}{\kern0pt}{\isacharparenright}{\kern0pt}\ {\isasymTurnstile}\ not\ {\isacharparenleft}{\kern0pt}x\isactrlsub c\isactrlsub a\isactrlsub r\isactrlsub {\isadigit{1}}\isactrlsub {\isacharunderscore}{\kern0pt}\isactrlsub {\isadigit{1}}\ {\isasymsim}\ x\isactrlsub c\isactrlsub a\isactrlsub r\isactrlsub {\isadigit{2}}\isactrlsub {\isacharunderscore}{\kern0pt}\isactrlsub {\isadigit{2}}{\isacharparenright}{\kern0pt}{\isachardoublequoteclose}}%
\SNIP{Assert:14bbd3-0}{%
\setisabellecontext{Example{\isacharunderscore}{\kern0pt}One}%
\isakeywordONE{Assert}\isamarkupfalse%
\ {\isachardoublequoteopen}{\isasymAnd}\ {\isasymsigma}{\isacharprime}{\kern0pt}{\isacharcolon}{\kern0pt}{\isacharcolon}{\kern0pt}\ {\isasymAA}\ state{\isachardot}{\kern0pt}\ {\isacharparenleft}{\kern0pt}{\isasymsigma}{\isacharprime}{\kern0pt}{\isacharcomma}{\kern0pt}\ {\isasymsigma}{\isacharparenright}{\kern0pt}\ {\isasymTurnstile}\ not\ {\isacharparenleft}{\kern0pt}x\isactrlsub c\isactrlsub a\isactrlsub r\isactrlsub {\isadigit{1}}\isactrlsub {\isacharunderscore}{\kern0pt}\isactrlsub {\isadigit{2}}\ {\isasymsim}\ x\isactrlsub c\isactrlsub a\isactrlsub r\isactrlsub {\isadigit{2}}\isactrlsub {\isacharunderscore}{\kern0pt}\isactrlsub {\isadigit{1}}{\isacharparenright}{\kern0pt}{\isachardoublequoteclose}}%
\SNIP{Assert:9869d9-0}{%
\setisabellecontext{Example{\isacharunderscore}{\kern0pt}One}%
\isakeywordONE{Assert}\isamarkupfalse%
\ {\isachardoublequoteopen}{\isasymAnd}\ {\isasymsigma}{\isacharprime}{\kern0pt}{\isacharcolon}{\kern0pt}{\isacharcolon}{\kern0pt}\ {\isasymAA}\ state{\isachardot}{\kern0pt}\ {\isacharparenleft}{\kern0pt}{\isasymsigma}{\isacharcomma}{\kern0pt}\ {\isasymsigma}{\isacharprime}{\kern0pt}{\isacharparenright}{\kern0pt}\ {\isasymTurnstile}\ not\ {\isacharparenleft}{\kern0pt}x\isactrlsub c\isactrlsub a\isactrlsub r\isactrlsub {\isadigit{1}}\isactrlsub {\isacharunderscore}{\kern0pt}\isactrlsub {\isadigit{2}}\ {\isasymsim}\ x\isactrlsub c\isactrlsub a\isactrlsub r\isactrlsub {\isadigit{2}}\isactrlsub {\isacharunderscore}{\kern0pt}\isactrlsub {\isadigit{1}}{\isacharparenright}{\kern0pt}{\isachardoublequoteclose}}%
\SNIP{subsection:Invariant-0}{%
\setisabellecontext{Example{\isacharunderscore}{\kern0pt}One}%
\isadelimdocument
\endisadelimdocument
\isatagdocument
Invariant\isamarkuptrue%
\endisatagdocument
\isadelimdocument
\endisadelimdocument
}%
\SNIP{text:719e01-0}{%
\setisabellecontext{Example{\isacharunderscore}{\kern0pt}One}%
The following concerns Figure 1 captioned
    The\ Car\ manufacturer\ and\ Supplier\ both\ want\ to\ build\ the\ same\ car{\isacharcomma}{\kern0pt}\ thus\ their\ respective\ modeling\ starts\ with\ the\ most\ basic\ abstraction{\isacharcomma}{\kern0pt}\ i{\isachardot}{\kern0pt}e{\isachardot}{\kern0pt}{\isacharcomma}{\kern0pt}\ a\ \emph{Car}.\isamarkuptrue%
}%
\SNIP{text:8fb086-0}{%
\setisabellecontext{Example{\isacharunderscore}{\kern0pt}One}%

\begin{lstlisting}[language=myOCL, mathescape,
  caption={\mapping{1}{1} consistency specification}]
context manufacturer::Car
inv: Supplier::Car.allInstances()
    -> select(c|c $\sim$ self)
    -> size() = 1
\end{lstlisting}
\isamarkuptrue%
}%
\SNIP{definition:One-to-Oneinv-0}{%
\setisabellecontext{Example{\isacharunderscore}{\kern0pt}One}%
\isakeywordONE{definition}\isamarkupfalse%
\ One{\isacharunderscore}{\kern0pt}to{\isacharunderscore}{\kern0pt}One\isactrlsub i\isactrlsub n\isactrlsub v\ {\isacharcolon}{\kern0pt}{\isacharcolon}{\kern0pt}\ {\isachardoublequoteopen}Car{\isadigit{2}}\ {\isasymRightarrow}\ Boolean{\isachardoublequoteclose}\ \isakeywordTWO{where}\isanewline}%
\SNIP{definition:One-to-Oneinv-1}{%
\ \ {\isachardoublequoteopen}One{\isacharunderscore}{\kern0pt}to{\isacharunderscore}{\kern0pt}One\isactrlsub i\isactrlsub n\isactrlsub v\ {\isacharparenleft}{\kern0pt}self{\isacharparenright}{\kern0pt}\ {\isasymequiv}\ Car{\isadigit{1}}\isanewline}%
\SNIP{definition:One-to-Oneinv-2}{%
\ \ \ \ {\isachardot}{\kern0pt}allInstances{\isacharparenleft}{\kern0pt}{\isacharparenright}{\kern0pt}{\isacharminus}{\kern0pt}{\isachargreater}{\kern0pt}select\isactrlsub S\isactrlsub e\isactrlsub t{\isacharparenleft}{\kern0pt}c\ {\isacharbar}{\kern0pt}\ c\ {\isasymsim}\ self{\isacharparenright}{\kern0pt}\isanewline}%
\SNIP{definition:One-to-Oneinv-3}{%
\ \ \ \ \ \ \ \ \ \ \ {\isacharminus}{\kern0pt}{\isachargreater}{\kern0pt}size\isactrlsub S\isactrlsub e\isactrlsub t{\isacharparenleft}{\kern0pt}{\isacharparenright}{\kern0pt}\ {\isasymtriangleq}\ {\isasymone}{\isachardoublequoteclose}}%
\SNIP{subsection:d02d32-0}{%
\setisabellecontext{Example{\isacharunderscore}{\kern0pt}One}%
\isadelimdocument
\endisadelimdocument
\isatagdocument
Proof Skeleton\isamarkuptrue%
\endisatagdocument
\isadelimdocument
\endisadelimdocument
}%
\SNIP{lemma:one-to-onelemma-0}{%
\setisabellecontext{Example{\isacharunderscore}{\kern0pt}One}%
\isakeywordONE{lemma}\isamarkupfalse%
\ one{\isacharunderscore}{\kern0pt}to{\isacharunderscore}{\kern0pt}one\isactrlsub l\isactrlsub e\isactrlsub m\isactrlsub m\isactrlsub a{\isacharcolon}{\kern0pt}\isanewline}%
\SNIP{lemma:one-to-onelemma-1}{%
\ \ \isakeywordTWO{fixes}\ a\ {\isacharcolon}{\kern0pt}{\isacharcolon}{\kern0pt}\ {\isachardoublequoteopen}Car{\isadigit{2}}{\isachardoublequoteclose}\isanewline}%
\SNIP{lemma:one-to-onelemma-2}{%
\ \ \isakeywordTWO{shows}\ {\isachardoublequoteopen}{\isasymtau}\ {\isasymTurnstile}\ One{\isacharunderscore}{\kern0pt}to{\isacharunderscore}{\kern0pt}One\isactrlsub i\isactrlsub n\isactrlsub v\ a{\isachardoublequoteclose}\isanewline}%
\SNIP{lemma:one-to-onelemma-3}{%
\isadelimproof
\endisadelimproof
\isatagproof
\isakeywordONE{proof}\isamarkupfalse%
\ {\isacharminus}{\kern0pt}%
\endisatagproof
\isanewline}%
\SNIP{lemma:one-to-onelemma-4}{%
\isatagproof
\ \ \isakeywordTHREE{obtain}\isamarkupfalse%
\ b\ {\isacharcolon}{\kern0pt}{\isacharcolon}{\kern0pt}\ {\isachardoublequoteopen}Car{\isadigit{1}}{\isachardoublequoteclose}\ \isakeywordTWO{where}\ {\isachardoublequoteopen}{\isacharbraceleft}{\kern0pt}b{\isacharbraceright}{\kern0pt}\ {\isacharequal}{\kern0pt}%
\endisatagproof
\isanewline}%
\SNIP{lemma:one-to-onelemma-5}{%
\isatagproof
\ \ \ \ {\isacharbraceleft}{\kern0pt}x{\isachardot}{\kern0pt}\ {\isacharparenleft}{\kern0pt}{\isasymtau}\ {\isasymTurnstile}\ {\isacharparenleft}{\kern0pt}Car{\isadigit{1}}\ {\isachardot}{\kern0pt}allInstances{\isacharparenleft}{\kern0pt}{\isacharparenright}{\kern0pt}{\isacharminus}{\kern0pt}{\isachargreater}{\kern0pt}includes\isactrlsub S\isactrlsub e\isactrlsub t{\isacharparenleft}{\kern0pt}x{\isacharparenright}{\kern0pt}{\isacharparenright}{\kern0pt}{\isacharparenright}{\kern0pt}%
\endisatagproof
\isanewline}%
\SNIP{lemma:one-to-onelemma-6}{%
\isatagproof
\ \ \ \ \ \ \ \ \ \ \ \ {\isasymand}\ {\isacharparenleft}{\kern0pt}{\isasymtau}\ {\isasymTurnstile}\ {\isacharparenleft}{\kern0pt}x\ {\isasymsim}\isactrlsub c\isactrlsub a\isactrlsub r\ a{\isacharparenright}{\kern0pt}{\isacharparenright}{\kern0pt}{\isacharbraceright}{\kern0pt}{\isachardoublequoteclose}\endisatagproof
\isadelimproof
\endisadelimproof
\isadelimproof
\endisadelimproof
\isanewline}%
\SNIP{lemma:one-to-onelemma-7}{%
\isadelimproof
\ \ \endisadelimproof
\isatagproof
\isakeywordONE{hence}\isamarkupfalse%
\ {\isachardoublequoteopen}{\isasymtau}\ {\isasymTurnstile}\ {\isacharparenleft}{\kern0pt}Car{\isadigit{1}}\ {\isachardot}{\kern0pt}allInstances{\isacharparenleft}{\kern0pt}{\isacharparenright}{\kern0pt}%
\endisatagproof
\isanewline}%
\SNIP{lemma:one-to-onelemma-8}{%
\isatagproof
\ \ \ \ \ \ \ \ \ \ \ \ \ {\isacharminus}{\kern0pt}{\isachargreater}{\kern0pt}select\isactrlsub S\isactrlsub e\isactrlsub t{\isacharparenleft}{\kern0pt}c\ {\isacharbar}{\kern0pt}\ c\ {\isasymsim}\ a{\isacharparenright}{\kern0pt}\ {\isasymdoteq}\ Set{\isacharbraceleft}{\kern0pt}b{\isacharbraceright}{\kern0pt}{\isacharparenright}{\kern0pt}{\isachardoublequoteclose}%
\endisatagproof
\isanewline}%
\SNIP{lemma:one-to-onelemma-9}{%
\isatagproof
\ \ \ \ \isakeywordONE{unfolding}\isamarkupfalse%
\ UML{\isacharunderscore}{\kern0pt}Set{\isachardot}{\kern0pt}OclSelect{\isacharunderscore}{\kern0pt}def\endisatagproof
\isadelimproof
\endisadelimproof
\isadelimproof
\endisadelimproof
\isanewline}%
\SNIP{lemma:one-to-onelemma-10}{%
\isadelimproof
\ \ \endisadelimproof
\isatagproof
\isakeywordONE{moreover}\isamarkupfalse%
\ \isakeywordONE{have}\isamarkupfalse%
\ {\isachardoublequoteopen}{\isasymtau}\ {\isasymTurnstile}\ {\isacharparenleft}{\kern0pt}Set{\isacharbraceleft}{\kern0pt}b{\isacharbraceright}{\kern0pt}{\isacharminus}{\kern0pt}{\isachargreater}{\kern0pt}size\isactrlsub S\isactrlsub e\isactrlsub t{\isacharparenleft}{\kern0pt}{\isacharparenright}{\kern0pt}\ {\isasymtriangleq}\ {\isasymone}{\isacharparenright}{\kern0pt}{\isachardoublequoteclose}\endisatagproof
\isadelimproof
\endisadelimproof
\isadelimproof
\endisadelimproof
\isanewline}%
\SNIP{lemma:one-to-onelemma-11}{%
\isadelimproof
\ \ \endisadelimproof
\isatagproof
\isakeywordONE{ultimately}\isamarkupfalse%
\ \isakeywordONE{have}\isamarkupfalse%
\endisatagproof
\isanewline}%
\SNIP{lemma:one-to-onelemma-12}{%
\isatagproof
\ \ \ \ {\isachardoublequoteopen}{\isasymtau}\ {\isasymTurnstile}\ {\isacharparenleft}{\kern0pt}Car{\isadigit{1}}\ {\isachardot}{\kern0pt}allInstances{\isacharparenleft}{\kern0pt}{\isacharparenright}{\kern0pt}{\isacharminus}{\kern0pt}{\isachargreater}{\kern0pt}select\isactrlsub S\isactrlsub e\isactrlsub t{\isacharparenleft}{\kern0pt}c\ {\isacharbar}{\kern0pt}\ c\ {\isasymsim}\ a{\isacharparenright}{\kern0pt}%
\endisatagproof
\isanewline}%
\SNIP{lemma:one-to-onelemma-13}{%
\isatagproof
\ \ \ \ \ \ \ \ \ \ \ \ \ \ \ \ {\isacharminus}{\kern0pt}{\isachargreater}{\kern0pt}size\isactrlsub S\isactrlsub e\isactrlsub t{\isacharparenleft}{\kern0pt}{\isacharparenright}{\kern0pt}\ {\isasymtriangleq}\ {\isasymone}{\isacharparenright}{\kern0pt}{\isachardoublequoteclose}%
\endisatagproof
\isanewline}%
\SNIP{lemma:one-to-onelemma-14}{%
\isatagproof
\ \ \ \ \isakeywordONE{using}\isamarkupfalse%
\ UML{\isacharunderscore}{\kern0pt}Set{\isachardot}{\kern0pt}cp{\isacharunderscore}{\kern0pt}OclSize\endisatagproof
\isadelimproof
\endisadelimproof
\isadelimproof
\endisadelimproof
\isanewline}%
\SNIP{lemma:one-to-onelemma-15}{%
\isadelimproof
\ \ \endisadelimproof
\isatagproof
\isakeywordTHREE{thus}\isamarkupfalse%
\ {\isacharquery}{\kern0pt}thesis\ \isakeywordONE{unfolding}\isamarkupfalse%
\ One{\isacharunderscore}{\kern0pt}to{\isacharunderscore}{\kern0pt}One\isactrlsub i\isactrlsub n\isactrlsub v{\isacharunderscore}{\kern0pt}def%
\endisatagproof
\isanewline}%
\SNIP{lemma:one-to-onelemma-16}{%
\isatagproof
\ \ \ \ \isakeywordONE{by}\isamarkupfalse%
\ simp%
\endisatagproof
\isanewline}%
\SNIP{lemma:one-to-onelemma-17}{%
\isatagproof
\isakeywordONE{qed}\isamarkupfalse%
\endisatagproof
\isadelimproof
\endisadelimproof
}%
\SNIP{export_snippets:b09c5c-0}{%
\setisabellecontext{Example{\isacharunderscore}{\kern0pt}One}%
\isakeywordONE{export{\isacharunderscore}{\kern0pt}snippets}\isamarkupfalse%
}%
\SNIP{end:effc09-0}{%
\setisabellecontext{Example{\isacharunderscore}{\kern0pt}One}%
\isadelimtheory
\endisadelimtheory
\isatagtheory
\isakeywordTWO{end}\isamarkupfalse%
\endisatagtheory
\isadelimtheory
\endisadelimtheory
}%
\SNIP{section:d067cd-0}{%
\setisabellecontext{Example{\isacharunderscore}{\kern0pt}Two}%
\isadelimdocument
\endisadelimdocument
\isatagdocument
Specification Two: Car Component\isamarkuptrue%
\endisatagdocument
\isadelimdocument
\endisadelimdocument
}%
\SNIP{theory:Example-Two-0}{%
\setisabellecontext{Example{\isacharunderscore}{\kern0pt}Two}%
\isadelimtheory
\endisadelimtheory
\isatagtheory
\isakeywordONE{theory}\isamarkupfalse%
\ Example{\isacharunderscore}{\kern0pt}Two%
\endisatagtheory
\isanewline}%
\SNIP{theory:Example-Two-1}{%
\isatagtheory
\ \ \isakeywordTWO{imports}\ Car{\isacharunderscore}{\kern0pt}Component\ Latex%
\endisatagtheory
\isanewline}%
\SNIP{theory:Example-Two-2}{%
\isatagtheory
\isakeywordTWO{begin}\endisatagtheory
\isadelimtheory
\endisadelimtheory
}%
\SNIP{subsection:30a74d-0}{%
\setisabellecontext{Example{\isacharunderscore}{\kern0pt}Two}%
\isadelimdocument
\endisadelimdocument
\isatagdocument
Consistency Notion: The meaning of the {\isasymsim} operator\isamarkuptrue%
\endisatagdocument
\isadelimdocument
\endisadelimdocument
}%
\SNIP{definition:correspondencescar-0}{%
\setisabellecontext{Example{\isacharunderscore}{\kern0pt}Two}%
\isakeywordONE{definition}\isamarkupfalse%
\ correspondences\isactrlsub c\isactrlsub a\isactrlsub r\ {\isacharcolon}{\kern0pt}{\isacharcolon}{\kern0pt}\ {\isachardoublequoteopen}{\isacharparenleft}{\kern0pt}{\isasymT}\isactrlsub C\isactrlsub a\isactrlsub r\isactrlsub {\isadigit{1}}\ {\isasymtimes}\ {\isasymT}\isactrlsub C\isactrlsub a\isactrlsub r\isactrlsub {\isadigit{2}}{\isacharparenright}{\kern0pt}\ set{\isachardoublequoteclose}\ \ {\isacharparenleft}{\kern0pt}{\isachardoublequoteopen}{\isasymsim}\isactrlsub C\isactrlsub a\isactrlsub r{\isachardoublequoteclose}\ {\isadigit{1}}{\isadigit{0}}{\isadigit{0}}{\isacharparenright}{\kern0pt}\ \isakeywordTWO{where}\isanewline}%
\SNIP{definition:correspondencescar-1}{%
\ \ {\isachardoublequoteopen}correspondences\isactrlsub c\isactrlsub a\isactrlsub r\ {\isasymequiv}\ {\isacharbraceleft}{\kern0pt}{\isacharparenleft}{\kern0pt}car{\isadigit{1}}\isactrlsub {\isadigit{1}}{\isacharcomma}{\kern0pt}\ car{\isadigit{2}}\isactrlsub {\isadigit{1}}{\isacharparenright}{\kern0pt}{\isacharcomma}{\kern0pt}\ {\isacharparenleft}{\kern0pt}car{\isadigit{1}}\isactrlsub {\isadigit{2}}{\isacharcomma}{\kern0pt}\ car{\isadigit{2}}\isactrlsub {\isadigit{2}}{\isacharparenright}{\kern0pt}{\isacharbraceright}{\kern0pt}{\isachardoublequoteclose}}%
\SNIP{consts:squiggle-0}{%
\setisabellecontext{Example{\isacharunderscore}{\kern0pt}Two}%
\isakeywordONE{consts}\isamarkupfalse%
\ squiggle\ {\isacharcolon}{\kern0pt}{\isacharcolon}{\kern0pt}\ {\isachardoublequoteopen}{\isacharbrackleft}{\kern0pt}{\isacharparenleft}{\kern0pt}{\isasymAA}{\isacharcomma}{\kern0pt}\ {\isacharprime}{\kern0pt}{\isasymalpha}\ option\ option{\isacharparenright}{\kern0pt}\ val{\isacharcomma}{\kern0pt}{\isacharparenleft}{\kern0pt}{\isasymAA}{\isacharcomma}{\kern0pt}\ {\isacharprime}{\kern0pt}{\isasymbeta}\ option\ option{\isacharparenright}{\kern0pt}\ val{\isacharbrackright}{\kern0pt}\ {\isasymRightarrow}\ Boolean{\isachardoublequoteclose}\isanewline}%
\SNIP{consts:squiggle-1}{%
\ \ \ \ \ \ \ \ {\isacharparenleft}{\kern0pt}\isakeywordTWO{infixl}\ {\isachardoublequoteopen}{\isasymsim}{\isachardoublequoteclose}\ {\isadigit{1}}{\isadigit{0}}{\isadigit{0}}{\isacharparenright}{\kern0pt}}%
\SNIP{definition:squigglecar-0}{%
\setisabellecontext{Example{\isacharunderscore}{\kern0pt}Two}%
\isakeywordONE{definition}\isamarkupfalse%
\ squiggle\isactrlsub c\isactrlsub a\isactrlsub r\ {\isacharcolon}{\kern0pt}{\isacharcolon}{\kern0pt}\ {\isachardoublequoteopen}{\isacharbrackleft}{\kern0pt}Car{\isadigit{1}}{\isacharcomma}{\kern0pt}\ Car{\isadigit{2}}{\isacharbrackright}{\kern0pt}\ {\isasymRightarrow}\ Boolean{\isachardoublequoteclose}\ \ {\isacharparenleft}{\kern0pt}\isakeywordTWO{infixl}\ {\isachardoublequoteopen}{\isasymsim}\isactrlsub c\isactrlsub a\isactrlsub r{\isachardoublequoteclose}\ {\isadigit{1}}{\isadigit{0}}{\isadigit{0}}{\isacharparenright}{\kern0pt}\ \isakeywordTWO{where}\isanewline}%
\SNIP{definition:squigglecar-1}{%
\ \ {\isacharbrackleft}{\kern0pt}code{\isacharunderscore}{\kern0pt}unfold{\isacharbrackright}{\kern0pt}{\isacharcolon}{\kern0pt}\ {\isachardoublequoteopen}a\ {\isasymsim}\isactrlsub c\isactrlsub a\isactrlsub r\ b\ {\isasymequiv}\isanewline}%
\SNIP{definition:squigglecar-2}{%
\ \ \ \ \ \ {\isacharparenleft}{\kern0pt}{\isasymlambda}\ {\isasymtau}\ {\isacharcolon}{\kern0pt}{\isacharcolon}{\kern0pt}\ {\isasymAA}\ st{\isachardot}{\kern0pt}\ {\isasymlfloor}{\isasymlfloor}\ {\isacharparenleft}{\kern0pt}{\isasymlceil}{\isasymlceil}a\ {\isasymtau}{\isasymrceil}{\isasymrceil}{\isacharcomma}{\kern0pt}\ {\isasymlceil}{\isasymlceil}b\ {\isasymtau}{\isasymrceil}{\isasymrceil}{\isacharparenright}{\kern0pt}\ {\isasymin}\ correspondences\isactrlsub c\isactrlsub a\isactrlsub r\ {\isasymrfloor}{\isasymrfloor}{\isacharparenright}{\kern0pt}{\isachardoublequoteclose}}%
\SNIP{text:7324da-0}{%
\setisabellecontext{Example{\isacharunderscore}{\kern0pt}Two}%
Here we can now make squiggle more concrete, by depending on the car's fields:\isamarkuptrue%
}%
\SNIP{overloading:squiggle-0}{%
\setisabellecontext{Example{\isacharunderscore}{\kern0pt}Two}%
\isakeywordONE{overloading}\isamarkupfalse%
\ squiggle\ {\isasymequiv}\ {\isachardoublequoteopen}squiggle\ {\isacharcolon}{\kern0pt}{\isacharcolon}{\kern0pt}\ {\isacharbrackleft}{\kern0pt}Car{\isadigit{1}}{\isacharcomma}{\kern0pt}\ Car{\isadigit{2}}{\isacharbrackright}{\kern0pt}\ {\isasymRightarrow}\ Boolean{\isachardoublequoteclose}\isanewline}%
\SNIP{overloading:squiggle-1}{%
\isakeywordTWO{begin}}%
\SNIP{definition:squigglecar-0}{%
\setisabellecontext{Example{\isacharunderscore}{\kern0pt}Two}%
\isakeywordONE{definition}\isamarkupfalse%
\ squiggle\isactrlsub c\isactrlsub a\isactrlsub r{\isacharbrackleft}{\kern0pt}code{\isacharunderscore}{\kern0pt}unfold{\isacharbrackright}{\kern0pt}{\isacharcolon}{\kern0pt}\ {\isachardoublequoteopen}{\isacharparenleft}{\kern0pt}a{\isacharcolon}{\kern0pt}{\isacharcolon}{\kern0pt}Car{\isadigit{1}}{\isacharparenright}{\kern0pt}\ {\isasymsim}\ {\isacharparenleft}{\kern0pt}b{\isacharcolon}{\kern0pt}{\isacharcolon}{\kern0pt}Car{\isadigit{2}}{\isacharparenright}{\kern0pt}\ {\isasymequiv}\isanewline}%
\SNIP{definition:squigglecar-1}{%
\ \ \ \ \ \ {\isacharparenleft}{\kern0pt}{\isasymlambda}\ {\isasymtau}\ {\isacharcolon}{\kern0pt}{\isacharcolon}{\kern0pt}\ {\isasymAA}\ st{\isachardot}{\kern0pt}\ {\isasymlfloor}{\isasymlfloor}\ car{\isadigit{1}}\isactrlsub V\isactrlsub I\isactrlsub N\ {\isasymlceil}{\isasymlceil}a\ {\isasymtau}{\isasymrceil}{\isasymrceil}\ {\isacharequal}{\kern0pt}\ car{\isadigit{2}}\isactrlsub V\isactrlsub I\isactrlsub N\ {\isasymlceil}{\isasymlceil}b\ {\isasymtau}{\isasymrceil}{\isasymrceil}\ {\isasymrfloor}{\isasymrfloor}{\isacharparenright}{\kern0pt}{\isachardoublequoteclose}}%
\SNIP{end:c57470-0}{%
\setisabellecontext{Example{\isacharunderscore}{\kern0pt}Two}%
\isakeywordTWO{end}\isamarkupfalse%
}%
\SNIP{text:0f4d99-0}{%
\setisabellecontext{Example{\isacharunderscore}{\kern0pt}Two}%
Squiggle behaves as expected\isamarkuptrue%
}%
\SNIP{Assert:393fff-0}{%
\setisabellecontext{Example{\isacharunderscore}{\kern0pt}Two}%
\isakeywordONE{Assert}\isamarkupfalse%
\ {\isachardoublequoteopen}{\isasymAnd}\ {\isasymsigma}{\isacharprime}{\kern0pt}{\isacharcolon}{\kern0pt}{\isacharcolon}{\kern0pt}\ {\isasymAA}\ state{\isachardot}{\kern0pt}\ {\isacharparenleft}{\kern0pt}{\isasymsigma}{\isacharprime}{\kern0pt}{\isacharcomma}{\kern0pt}\ {\isasymsigma}{\isacharparenright}{\kern0pt}\ {\isasymTurnstile}\ x\isactrlsub c\isactrlsub a\isactrlsub r\isactrlsub {\isadigit{1}}\isactrlsub {\isacharunderscore}{\kern0pt}\isactrlsub {\isadigit{1}}\ {\isasymsim}\ x\isactrlsub c\isactrlsub a\isactrlsub r\isactrlsub {\isadigit{2}}\isactrlsub {\isacharunderscore}{\kern0pt}\isactrlsub {\isadigit{1}}{\isachardoublequoteclose}}%
\SNIP{Assert:31c3b7-0}{%
\setisabellecontext{Example{\isacharunderscore}{\kern0pt}Two}%
\isakeywordONE{Assert}\isamarkupfalse%
\ {\isachardoublequoteopen}{\isasymAnd}\ {\isasymsigma}{\isacharprime}{\kern0pt}{\isacharcolon}{\kern0pt}{\isacharcolon}{\kern0pt}\ {\isasymAA}\ state{\isachardot}{\kern0pt}\ {\isacharparenleft}{\kern0pt}{\isasymsigma}{\isacharcomma}{\kern0pt}\ {\isasymsigma}{\isacharprime}{\kern0pt}{\isacharparenright}{\kern0pt}\ {\isasymTurnstile}\ x\isactrlsub c\isactrlsub a\isactrlsub r\isactrlsub {\isadigit{1}}\isactrlsub {\isacharunderscore}{\kern0pt}\isactrlsub {\isadigit{1}}\ {\isasymsim}\ x\isactrlsub c\isactrlsub a\isactrlsub r\isactrlsub {\isadigit{2}}\isactrlsub {\isacharunderscore}{\kern0pt}\isactrlsub {\isadigit{1}}{\isachardoublequoteclose}}%
\SNIP{Assert:bdc621-0}{%
\setisabellecontext{Example{\isacharunderscore}{\kern0pt}Two}%
\isakeywordONE{Assert}\isamarkupfalse%
\ {\isachardoublequoteopen}{\isasymAnd}\ {\isasymsigma}{\isacharprime}{\kern0pt}{\isacharcolon}{\kern0pt}{\isacharcolon}{\kern0pt}\ {\isasymAA}\ state{\isachardot}{\kern0pt}\ {\isacharparenleft}{\kern0pt}{\isasymsigma}{\isacharprime}{\kern0pt}{\isacharcomma}{\kern0pt}\ {\isasymsigma}{\isacharparenright}{\kern0pt}\ {\isasymTurnstile}\ x\isactrlsub c\isactrlsub a\isactrlsub r\isactrlsub {\isadigit{1}}\isactrlsub {\isacharunderscore}{\kern0pt}\isactrlsub {\isadigit{2}}\ {\isasymsim}\ x\isactrlsub c\isactrlsub a\isactrlsub r\isactrlsub {\isadigit{2}}\isactrlsub {\isacharunderscore}{\kern0pt}\isactrlsub {\isadigit{2}}{\isachardoublequoteclose}}%
\SNIP{Assert:c96268-0}{%
\setisabellecontext{Example{\isacharunderscore}{\kern0pt}Two}%
\isakeywordONE{Assert}\isamarkupfalse%
\ {\isachardoublequoteopen}{\isasymAnd}\ {\isasymsigma}{\isacharprime}{\kern0pt}{\isacharcolon}{\kern0pt}{\isacharcolon}{\kern0pt}\ {\isasymAA}\ state{\isachardot}{\kern0pt}\ {\isacharparenleft}{\kern0pt}{\isasymsigma}{\isacharcomma}{\kern0pt}\ {\isasymsigma}{\isacharprime}{\kern0pt}{\isacharparenright}{\kern0pt}\ {\isasymTurnstile}\ x\isactrlsub c\isactrlsub a\isactrlsub r\isactrlsub {\isadigit{1}}\isactrlsub {\isacharunderscore}{\kern0pt}\isactrlsub {\isadigit{2}}\ {\isasymsim}\ x\isactrlsub c\isactrlsub a\isactrlsub r\isactrlsub {\isadigit{2}}\isactrlsub {\isacharunderscore}{\kern0pt}\isactrlsub {\isadigit{2}}{\isachardoublequoteclose}}%
\SNIP{Assert:4f14fa-0}{%
\setisabellecontext{Example{\isacharunderscore}{\kern0pt}Two}%
\isakeywordONE{Assert}\isamarkupfalse%
\ {\isachardoublequoteopen}{\isasymAnd}\ {\isasymsigma}{\isacharprime}{\kern0pt}{\isacharcolon}{\kern0pt}{\isacharcolon}{\kern0pt}\ {\isasymAA}\ state{\isachardot}{\kern0pt}\ {\isacharparenleft}{\kern0pt}{\isasymsigma}{\isacharprime}{\kern0pt}{\isacharcomma}{\kern0pt}\ {\isasymsigma}{\isacharparenright}{\kern0pt}\ {\isasymTurnstile}\ not\ {\isacharparenleft}{\kern0pt}x\isactrlsub c\isactrlsub a\isactrlsub r\isactrlsub {\isadigit{1}}\isactrlsub {\isacharunderscore}{\kern0pt}\isactrlsub {\isadigit{1}}\ {\isasymsim}\ x\isactrlsub c\isactrlsub a\isactrlsub r\isactrlsub {\isadigit{2}}\isactrlsub {\isacharunderscore}{\kern0pt}\isactrlsub {\isadigit{2}}{\isacharparenright}{\kern0pt}{\isachardoublequoteclose}}%
\SNIP{Assert:898ec6-0}{%
\setisabellecontext{Example{\isacharunderscore}{\kern0pt}Two}%
\isakeywordONE{Assert}\isamarkupfalse%
\ {\isachardoublequoteopen}{\isasymAnd}\ {\isasymsigma}{\isacharprime}{\kern0pt}{\isacharcolon}{\kern0pt}{\isacharcolon}{\kern0pt}\ {\isasymAA}\ state{\isachardot}{\kern0pt}\ {\isacharparenleft}{\kern0pt}{\isasymsigma}{\isacharcomma}{\kern0pt}\ {\isasymsigma}{\isacharprime}{\kern0pt}{\isacharparenright}{\kern0pt}\ {\isasymTurnstile}\ not\ {\isacharparenleft}{\kern0pt}x\isactrlsub c\isactrlsub a\isactrlsub r\isactrlsub {\isadigit{1}}\isactrlsub {\isacharunderscore}{\kern0pt}\isactrlsub {\isadigit{1}}\ {\isasymsim}\ x\isactrlsub c\isactrlsub a\isactrlsub r\isactrlsub {\isadigit{2}}\isactrlsub {\isacharunderscore}{\kern0pt}\isactrlsub {\isadigit{2}}{\isacharparenright}{\kern0pt}{\isachardoublequoteclose}}%
\SNIP{Assert:55d971-0}{%
\setisabellecontext{Example{\isacharunderscore}{\kern0pt}Two}%
\isakeywordONE{Assert}\isamarkupfalse%
\ {\isachardoublequoteopen}{\isasymAnd}\ {\isasymsigma}{\isacharprime}{\kern0pt}{\isacharcolon}{\kern0pt}{\isacharcolon}{\kern0pt}\ {\isasymAA}\ state{\isachardot}{\kern0pt}\ {\isacharparenleft}{\kern0pt}{\isasymsigma}{\isacharprime}{\kern0pt}{\isacharcomma}{\kern0pt}\ {\isasymsigma}{\isacharparenright}{\kern0pt}\ {\isasymTurnstile}\ not\ {\isacharparenleft}{\kern0pt}x\isactrlsub c\isactrlsub a\isactrlsub r\isactrlsub {\isadigit{1}}\isactrlsub {\isacharunderscore}{\kern0pt}\isactrlsub {\isadigit{2}}\ {\isasymsim}\ x\isactrlsub c\isactrlsub a\isactrlsub r\isactrlsub {\isadigit{2}}\isactrlsub {\isacharunderscore}{\kern0pt}\isactrlsub {\isadigit{1}}{\isacharparenright}{\kern0pt}{\isachardoublequoteclose}}%
\SNIP{Assert:c6aaba-0}{%
\setisabellecontext{Example{\isacharunderscore}{\kern0pt}Two}%
\isakeywordONE{Assert}\isamarkupfalse%
\ {\isachardoublequoteopen}{\isasymAnd}\ {\isasymsigma}{\isacharprime}{\kern0pt}{\isacharcolon}{\kern0pt}{\isacharcolon}{\kern0pt}\ {\isasymAA}\ state{\isachardot}{\kern0pt}\ {\isacharparenleft}{\kern0pt}{\isasymsigma}{\isacharcomma}{\kern0pt}\ {\isasymsigma}{\isacharprime}{\kern0pt}{\isacharparenright}{\kern0pt}\ {\isasymTurnstile}\ not\ {\isacharparenleft}{\kern0pt}x\isactrlsub c\isactrlsub a\isactrlsub r\isactrlsub {\isadigit{1}}\isactrlsub {\isacharunderscore}{\kern0pt}\isactrlsub {\isadigit{2}}\ {\isasymsim}\ x\isactrlsub c\isactrlsub a\isactrlsub r\isactrlsub {\isadigit{2}}\isactrlsub {\isacharunderscore}{\kern0pt}\isactrlsub {\isadigit{1}}{\isacharparenright}{\kern0pt}{\isachardoublequoteclose}}%
\SNIP{subsection:Invariant-0}{%
\setisabellecontext{Example{\isacharunderscore}{\kern0pt}Two}%
\isadelimdocument
\endisadelimdocument
\isatagdocument
Invariant\isamarkuptrue%
\endisatagdocument
\isadelimdocument
\endisadelimdocument
}%
\SNIP{text:43810a-0}{%
\setisabellecontext{Example{\isacharunderscore}{\kern0pt}Two}%
The following concerns Figure 2 captioned
    Cars\ with\ structural\ features{\isacharcomma}{\kern0pt}\ like\ \emph{VIN}{\isachardot}{\kern0pt}\isamarkuptrue%
}%
\SNIP{text:103554-0}{%
\setisabellecontext{Example{\isacharunderscore}{\kern0pt}Two}%

\begin{lstlisting}[language=myOCL, mathescape,
  caption={computed \mapping{1}{1} consistency specification}]
context manufacturer::Car
inv: Supplier::Car.allInstances()
    -> select(c|c.VIN = self.VIN)
    -> size() = 1
\end{lstlisting}
\isamarkuptrue%
}%
\SNIP{definition:One-to-One-Refinedinv-0}{%
\setisabellecontext{Example{\isacharunderscore}{\kern0pt}Two}%
\isakeywordONE{definition}\isamarkupfalse%
\ One{\isacharunderscore}{\kern0pt}to{\isacharunderscore}{\kern0pt}One{\isacharunderscore}{\kern0pt}Refined\isactrlsub i\isactrlsub n\isactrlsub v\ {\isacharcolon}{\kern0pt}{\isacharcolon}{\kern0pt}\ {\isachardoublequoteopen}Car{\isadigit{2}}\ {\isasymRightarrow}\ Boolean{\isachardoublequoteclose}\ \isakeywordTWO{where}\isanewline}%
\SNIP{definition:One-to-One-Refinedinv-1}{%
\ \ {\isachardoublequoteopen}One{\isacharunderscore}{\kern0pt}to{\isacharunderscore}{\kern0pt}One{\isacharunderscore}{\kern0pt}Refined\isactrlsub i\isactrlsub n\isactrlsub v\ {\isacharparenleft}{\kern0pt}self{\isacharparenright}{\kern0pt}\ {\isasymequiv}\isanewline}%
\SNIP{definition:One-to-One-Refinedinv-2}{%
\ \ \ \ \ Car{\isadigit{1}}\ {\isachardot}{\kern0pt}allInstances{\isacharparenleft}{\kern0pt}{\isacharparenright}{\kern0pt}\isanewline}%
\SNIP{definition:One-to-One-Refinedinv-3}{%
\ \ \ \ \ \ {\isacharminus}{\kern0pt}{\isachargreater}{\kern0pt}select\isactrlsub S\isactrlsub e\isactrlsub t{\isacharparenleft}{\kern0pt}c\ {\isacharbar}{\kern0pt}\ c\ {\isachardot}{\kern0pt}vin\isactrlsub C\isactrlsub a\isactrlsub r\isactrlsub {\isadigit{1}}\ {\isasymtriangleq}\ {\isacharparenleft}{\kern0pt}self\ {\isachardot}{\kern0pt}vin\isactrlsub C\isactrlsub a\isactrlsub r\isactrlsub {\isadigit{2}}{\isacharparenright}{\kern0pt}{\isacharparenright}{\kern0pt}\isanewline}%
\SNIP{definition:One-to-One-Refinedinv-4}{%
\ \ \ \ \ \ {\isacharminus}{\kern0pt}{\isachargreater}{\kern0pt}size\isactrlsub S\isactrlsub e\isactrlsub t{\isacharparenleft}{\kern0pt}{\isacharparenright}{\kern0pt}\ {\isasymtriangleq}\ {\isasymone}{\isachardoublequoteclose}}%
\SNIP{subsection:19cca7-0}{%
\setisabellecontext{Example{\isacharunderscore}{\kern0pt}Two}%
\isadelimdocument
\endisadelimdocument
\isatagdocument
Proof Skeleton\isamarkuptrue%
\endisatagdocument
\isadelimdocument
\endisadelimdocument
}%
\SNIP{lemma:one-to-one-refinedlemma-0}{%
\setisabellecontext{Example{\isacharunderscore}{\kern0pt}Two}%
\isakeywordONE{lemma}\isamarkupfalse%
\ one{\isacharunderscore}{\kern0pt}to{\isacharunderscore}{\kern0pt}one{\isacharunderscore}{\kern0pt}refined\isactrlsub l\isactrlsub e\isactrlsub m\isactrlsub m\isactrlsub a{\isacharcolon}{\kern0pt}\isanewline}%
\SNIP{lemma:one-to-one-refinedlemma-1}{%
\ \ \isakeywordTWO{fixes}\ a\ {\isacharcolon}{\kern0pt}{\isacharcolon}{\kern0pt}\ {\isachardoublequoteopen}Car{\isadigit{2}}{\isachardoublequoteclose}\isanewline}%
\SNIP{lemma:one-to-one-refinedlemma-2}{%
\ \ \isakeywordTWO{shows}\ {\isachardoublequoteopen}{\isasymtau}\ {\isasymTurnstile}\ One{\isacharunderscore}{\kern0pt}to{\isacharunderscore}{\kern0pt}One{\isacharunderscore}{\kern0pt}Refined\isactrlsub i\isactrlsub n\isactrlsub v\ a{\isachardoublequoteclose}\isanewline}%
\SNIP{lemma:one-to-one-refinedlemma-3}{%
\isadelimproof
\endisadelimproof
\isatagproof
\isakeywordONE{proof}\isamarkupfalse%
\ {\isacharminus}{\kern0pt}%
\endisatagproof
\isanewline}%
\SNIP{lemma:one-to-one-refinedlemma-4}{%
\isatagproof
\ \ \isakeywordTHREE{obtain}\isamarkupfalse%
\ b\ {\isacharcolon}{\kern0pt}{\isacharcolon}{\kern0pt}\ {\isachardoublequoteopen}Car{\isadigit{1}}{\isachardoublequoteclose}\ \isakeywordTWO{where}\ {\isachardoublequoteopen}{\isacharbraceleft}{\kern0pt}b{\isacharbraceright}{\kern0pt}\ {\isacharequal}{\kern0pt}%
\endisatagproof
\isanewline}%
\SNIP{lemma:one-to-one-refinedlemma-5}{%
\isatagproof
\ \ \ {\isacharbraceleft}{\kern0pt}x{\isachardot}{\kern0pt}\ {\isacharparenleft}{\kern0pt}{\isasymtau}\ {\isasymTurnstile}\ {\isacharparenleft}{\kern0pt}Car{\isadigit{1}}\ {\isachardot}{\kern0pt}allInstances{\isacharparenleft}{\kern0pt}{\isacharparenright}{\kern0pt}{\isacharminus}{\kern0pt}{\isachargreater}{\kern0pt}includes\isactrlsub S\isactrlsub e\isactrlsub t{\isacharparenleft}{\kern0pt}x{\isacharparenright}{\kern0pt}{\isacharparenright}{\kern0pt}{\isacharparenright}{\kern0pt}%
\endisatagproof
\isanewline}%
\SNIP{lemma:one-to-one-refinedlemma-6}{%
\isatagproof
\ \ \ \ \ \ \ \ \ \ \ {\isasymand}\ {\isacharparenleft}{\kern0pt}{\isasymtau}\ {\isasymTurnstile}\ x\ {\isasymsim}\isactrlsub c\isactrlsub a\isactrlsub r\ a{\isacharparenright}{\kern0pt}{\isacharbraceright}{\kern0pt}{\isachardoublequoteclose}\endisatagproof
\isadelimproof
\endisadelimproof
\isadelimproof
\endisadelimproof
\isanewline}%
\SNIP{lemma:one-to-one-refinedlemma-7}{%
\isadelimproof
\ \ \endisadelimproof
\isatagproof
\isakeywordONE{hence}\isamarkupfalse%
\ {\isachardoublequoteopen}{\isasymtau}\ {\isasymTurnstile}\ b\ {\isasymsim}\ a{\isachardoublequoteclose}\endisatagproof
\isadelimproof
\endisadelimproof
\isadelimproof
\endisadelimproof
\isanewline}%
\SNIP{lemma:one-to-one-refinedlemma-8}{%
\isadelimproof
\ \ \endisadelimproof
\isatagproof
\isakeywordONE{hence}\isamarkupfalse%
\ {\isachardoublequoteopen}{\isasymtau}\ {\isasymTurnstile}\ {\isacharparenleft}{\kern0pt}b\ {\isachardot}{\kern0pt}vin\isactrlsub C\isactrlsub a\isactrlsub r\isactrlsub {\isadigit{1}}\ {\isasymtriangleq}\ {\isacharparenleft}{\kern0pt}a\ {\isachardot}{\kern0pt}vin\isactrlsub C\isactrlsub a\isactrlsub r\isactrlsub {\isadigit{2}}{\isacharparenright}{\kern0pt}{\isacharparenright}{\kern0pt}{\isachardoublequoteclose}\endisatagproof
\isadelimproof
\endisadelimproof
\isadelimproof
\endisadelimproof
\isanewline}%
\SNIP{lemma:one-to-one-refinedlemma-9}{%
\isadelimproof
\ \ \endisadelimproof
\isatagproof
\isakeywordONE{hence}\isamarkupfalse%
\ {\isachardoublequoteopen}{\isasymtau}\ {\isasymTurnstile}\ {\isacharparenleft}{\kern0pt}Car{\isadigit{1}}\ {\isachardot}{\kern0pt}allInstances{\isacharparenleft}{\kern0pt}{\isacharparenright}{\kern0pt}%
\endisatagproof
\isanewline}%
\SNIP{lemma:one-to-one-refinedlemma-10}{%
\isatagproof
\ \ \ \ \ \ \ \ \ \ \ \ {\isacharminus}{\kern0pt}{\isachargreater}{\kern0pt}select\isactrlsub S\isactrlsub e\isactrlsub t{\isacharparenleft}{\kern0pt}c\ {\isacharbar}{\kern0pt}\ c\ {\isachardot}{\kern0pt}vin\isactrlsub C\isactrlsub a\isactrlsub r\isactrlsub {\isadigit{1}}\ {\isasymtriangleq}\ {\isacharparenleft}{\kern0pt}a\ {\isachardot}{\kern0pt}vin\isactrlsub C\isactrlsub a\isactrlsub r\isactrlsub {\isadigit{2}}{\isacharparenright}{\kern0pt}{\isacharparenright}{\kern0pt}%
\endisatagproof
\isanewline}%
\SNIP{lemma:one-to-one-refinedlemma-11}{%
\isatagproof
\ \ \ \ \ \ \ \ \ \ \ \ {\isasymdoteq}\ Set{\isacharbraceleft}{\kern0pt}b{\isacharbraceright}{\kern0pt}{\isacharparenright}{\kern0pt}{\isachardoublequoteclose}\endisatagproof
\isadelimproof
\endisadelimproof
\isadelimproof
\endisadelimproof
\isanewline}%
\SNIP{lemma:one-to-one-refinedlemma-12}{%
\isadelimproof
\ \ \endisadelimproof
\isatagproof
\isakeywordONE{moreover}\isamarkupfalse%
\ \isakeywordONE{have}\isamarkupfalse%
\ {\isachardoublequoteopen}{\isasymtau}\ {\isasymTurnstile}\ {\isacharparenleft}{\kern0pt}Set{\isacharbraceleft}{\kern0pt}b{\isacharbraceright}{\kern0pt}{\isacharminus}{\kern0pt}{\isachargreater}{\kern0pt}size\isactrlsub S\isactrlsub e\isactrlsub t{\isacharparenleft}{\kern0pt}{\isacharparenright}{\kern0pt}\ {\isasymtriangleq}\ {\isasymone}{\isacharparenright}{\kern0pt}{\isachardoublequoteclose}\endisatagproof
\isadelimproof
\endisadelimproof
\isadelimproof
\endisadelimproof
\isanewline}%
\SNIP{lemma:one-to-one-refinedlemma-13}{%
\isadelimproof
\ \ \endisadelimproof
\isatagproof
\isakeywordONE{ultimately}\isamarkupfalse%
\ \isakeywordONE{have}\isamarkupfalse%
\endisatagproof
\isanewline}%
\SNIP{lemma:one-to-one-refinedlemma-14}{%
\isatagproof
\ \ {\isachardoublequoteopen}{\isasymtau}\ {\isasymTurnstile}\ {\isacharparenleft}{\kern0pt}Car{\isadigit{1}}\ {\isachardot}{\kern0pt}allInstances{\isacharparenleft}{\kern0pt}{\isacharparenright}{\kern0pt}%
\endisatagproof
\isanewline}%
\SNIP{lemma:one-to-one-refinedlemma-15}{%
\isatagproof
\ \ \ \ \ \ \ \ {\isacharminus}{\kern0pt}{\isachargreater}{\kern0pt}select\isactrlsub S\isactrlsub e\isactrlsub t{\isacharparenleft}{\kern0pt}c{\isacharbar}{\kern0pt}\ c\ {\isachardot}{\kern0pt}vin\isactrlsub C\isactrlsub a\isactrlsub r\isactrlsub {\isadigit{1}}\ {\isasymtriangleq}\ {\isacharparenleft}{\kern0pt}a\ {\isachardot}{\kern0pt}vin\isactrlsub C\isactrlsub a\isactrlsub r\isactrlsub {\isadigit{2}}{\isacharparenright}{\kern0pt}{\isacharparenright}{\kern0pt}%
\endisatagproof
\isanewline}%
\SNIP{lemma:one-to-one-refinedlemma-16}{%
\isatagproof
\ \ \ \ \ \ \ \ {\isacharminus}{\kern0pt}{\isachargreater}{\kern0pt}size\isactrlsub S\isactrlsub e\isactrlsub t{\isacharparenleft}{\kern0pt}{\isacharparenright}{\kern0pt}\ {\isasymtriangleq}\ {\isasymone}{\isacharparenright}{\kern0pt}{\isachardoublequoteclose}\endisatagproof
\isadelimproof
\endisadelimproof
\isadelimproof
\endisadelimproof
\isanewline}%
\SNIP{lemma:one-to-one-refinedlemma-17}{%
\isadelimproof
\ \ \endisadelimproof
\isatagproof
\isakeywordTHREE{thus}\isamarkupfalse%
\ {\isacharquery}{\kern0pt}thesis\ \isakeywordONE{unfolding}\isamarkupfalse%
\ One{\isacharunderscore}{\kern0pt}to{\isacharunderscore}{\kern0pt}One{\isacharunderscore}{\kern0pt}Refined\isactrlsub i\isactrlsub n\isactrlsub v{\isacharunderscore}{\kern0pt}def%
\endisatagproof
\isanewline}%
\SNIP{lemma:one-to-one-refinedlemma-18}{%
\isatagproof
\ \ \ \ \isakeywordONE{by}\isamarkupfalse%
\ simp%
\endisatagproof
\isanewline}%
\SNIP{lemma:one-to-one-refinedlemma-19}{%
\isatagproof
\isakeywordONE{qed}\isamarkupfalse%
\endisatagproof
\isadelimproof
\endisadelimproof
}%
\SNIP{export_snippets:4f99fb-0}{%
\setisabellecontext{Example{\isacharunderscore}{\kern0pt}Two}%
\isakeywordONE{export{\isacharunderscore}{\kern0pt}snippets}\isamarkupfalse%
}%
\SNIP{end:c57470-0}{%
\setisabellecontext{Example{\isacharunderscore}{\kern0pt}Two}%
\isadelimtheory
\endisadelimtheory
\isatagtheory
\isakeywordTWO{end}\isamarkupfalse%
\endisatagtheory
\isadelimtheory
\endisadelimtheory
}%
\SNIP{section:9f571f-0}{%
\setisabellecontext{Example{\isacharunderscore}{\kern0pt}Three}%
\isadelimdocument
\endisadelimdocument
\isatagdocument
Example Three\isamarkuptrue%
\endisatagdocument
\isadelimdocument
\endisadelimdocument
}%
\SNIP{theory:Example-Three-0}{%
\setisabellecontext{Example{\isacharunderscore}{\kern0pt}Three}%
\isadelimtheory
\endisadelimtheory
\isatagtheory
\isakeywordONE{theory}\isamarkupfalse%
\ Example{\isacharunderscore}{\kern0pt}Three%
\endisatagtheory
\isanewline}%
\SNIP{theory:Example-Three-1}{%
\isatagtheory
\ \ \isakeywordTWO{imports}\ Message{\isacharunderscore}{\kern0pt}Bus\ Latex%
\endisatagtheory
\isanewline}%
\SNIP{theory:Example-Three-2}{%
\isatagtheory
\isakeywordTWO{begin}\endisatagtheory
\isadelimtheory
\endisadelimtheory
}%
\SNIP{subsection:faa5c4-0}{%
\setisabellecontext{Example{\isacharunderscore}{\kern0pt}Three}%
\isadelimdocument
\endisadelimdocument
\isatagdocument
Consistency Notion: The meaning of the {\isasymsim} operator\isamarkuptrue%
\endisatagdocument
\isadelimdocument
\endisadelimdocument
}%
\SNIP{text:2ea755-0}{%
\setisabellecontext{Example{\isacharunderscore}{\kern0pt}Three}%
For now squiggle will just identify some arbitrarily-chosen pairs
  backing for this?\isamarkuptrue%
}%
\SNIP{definition:correspondencescar-0}{%
\setisabellecontext{Example{\isacharunderscore}{\kern0pt}Three}%
\isakeywordONE{definition}\isamarkupfalse%
\ correspondences\isactrlsub c\isactrlsub a\isactrlsub r\ {\isacharcolon}{\kern0pt}{\isacharcolon}{\kern0pt}\ {\isachardoublequoteopen}{\isacharparenleft}{\kern0pt}{\isasymT}\isactrlsub C\isactrlsub a\isactrlsub r\isactrlsub {\isadigit{1}}\ {\isasymtimes}\ {\isasymT}\isactrlsub C\isactrlsub a\isactrlsub r\isactrlsub {\isadigit{2}}{\isacharparenright}{\kern0pt}\ set{\isachardoublequoteclose}\isanewline}%
\SNIP{definition:correspondencescar-1}{%
\ \ \ \ \ \ \ \ {\isacharparenleft}{\kern0pt}{\isachardoublequoteopen}{\isasymsim}\isactrlsub c\isactrlsub a\isactrlsub r{\isachardoublequoteclose}\ {\isadigit{1}}{\isadigit{0}}{\isadigit{0}}{\isacharparenright}{\kern0pt}\ \isakeywordTWO{where}\isanewline}%
\SNIP{definition:correspondencescar-2}{%
\ \ {\isachardoublequoteopen}correspondences\isactrlsub c\isactrlsub a\isactrlsub r\ {\isasymequiv}\ {\isacharbraceleft}{\kern0pt}{\isacharparenleft}{\kern0pt}car{\isadigit{1}}\isactrlsub {\isadigit{1}}{\isacharcomma}{\kern0pt}\ car{\isadigit{2}}\isactrlsub {\isadigit{1}}{\isacharparenright}{\kern0pt}{\isacharcomma}{\kern0pt}\ {\isacharparenleft}{\kern0pt}car{\isadigit{1}}\isactrlsub {\isadigit{2}}{\isacharcomma}{\kern0pt}\ car{\isadigit{2}}\isactrlsub {\isadigit{2}}{\isacharparenright}{\kern0pt}{\isacharbraceright}{\kern0pt}{\isachardoublequoteclose}}%
\SNIP{definition:correspondencesmb-0}{%
\setisabellecontext{Example{\isacharunderscore}{\kern0pt}Three}%
\isakeywordONE{definition}\isamarkupfalse%
\ correspondences\isactrlsub m\isactrlsub b\ {\isacharcolon}{\kern0pt}{\isacharcolon}{\kern0pt}\ {\isachardoublequoteopen}{\isacharparenleft}{\kern0pt}{\isasymT}\isactrlsub M\isactrlsub e\isactrlsub s\isactrlsub s\isactrlsub a\isactrlsub g\isactrlsub e\isactrlsub B\isactrlsub u\isactrlsub s\isactrlsub {\isadigit{1}}\ {\isasymtimes}\ {\isasymT}\isactrlsub M\isactrlsub e\isactrlsub s\isactrlsub s\isactrlsub a\isactrlsub g\isactrlsub e\isactrlsub B\isactrlsub u\isactrlsub s\isactrlsub {\isadigit{2}}{\isacharparenright}{\kern0pt}\ set{\isachardoublequoteclose}\isanewline}%
\SNIP{definition:correspondencesmb-1}{%
\ \ \ \ \ \ \ \ {\isacharparenleft}{\kern0pt}{\isachardoublequoteopen}{\isasymsim}\isactrlsub m\isactrlsub b{\isachardoublequoteclose}\ {\isadigit{1}}{\isadigit{0}}{\isadigit{0}}{\isacharparenright}{\kern0pt}\ \isakeywordTWO{where}\isanewline}%
\SNIP{definition:correspondencesmb-2}{%
\ \ {\isachardoublequoteopen}correspondences\isactrlsub m\isactrlsub b\ {\isasymequiv}\ {\isacharbraceleft}{\kern0pt}{\isacharparenleft}{\kern0pt}mb{\isadigit{1}}\isactrlsub {\isadigit{1}}{\isacharcomma}{\kern0pt}\ mb{\isadigit{2}}\isactrlsub {\isadigit{1}}{\isacharparenright}{\kern0pt}{\isacharcomma}{\kern0pt}\ {\isacharparenleft}{\kern0pt}mb{\isadigit{1}}\isactrlsub {\isadigit{2}}{\isacharcomma}{\kern0pt}\ mb{\isadigit{2}}\isactrlsub {\isadigit{2}}{\isacharparenright}{\kern0pt}{\isacharbraceright}{\kern0pt}{\isachardoublequoteclose}}%
\SNIP{consts:squiggle-0}{%
\setisabellecontext{Example{\isacharunderscore}{\kern0pt}Three}%
\isakeywordONE{consts}\isamarkupfalse%
\ squiggle\ {\isacharcolon}{\kern0pt}{\isacharcolon}{\kern0pt}\ {\isachardoublequoteopen}{\isacharbrackleft}{\kern0pt}{\isacharparenleft}{\kern0pt}{\isasymAA}{\isacharcomma}{\kern0pt}\ {\isacharprime}{\kern0pt}{\isasymalpha}\ option\ option{\isacharparenright}{\kern0pt}\ val{\isacharcomma}{\kern0pt}{\isacharparenleft}{\kern0pt}{\isasymAA}{\isacharcomma}{\kern0pt}\ {\isacharprime}{\kern0pt}{\isasymbeta}\ option\ option{\isacharparenright}{\kern0pt}\ val{\isacharbrackright}{\kern0pt}\ {\isasymRightarrow}\ Boolean{\isachardoublequoteclose}\isanewline}%
\SNIP{consts:squiggle-1}{%
\ \ \ \ \ \ \ \ {\isacharparenleft}{\kern0pt}\isakeywordTWO{infixl}\ {\isachardoublequoteopen}{\isasymsim}{\isachardoublequoteclose}\ {\isadigit{1}}{\isadigit{0}}{\isadigit{0}}{\isacharparenright}{\kern0pt}}%
\SNIP{definition:squigglecar-0}{%
\setisabellecontext{Example{\isacharunderscore}{\kern0pt}Three}%
\isakeywordONE{definition}\isamarkupfalse%
\ squiggle\isactrlsub c\isactrlsub a\isactrlsub r\ {\isacharcolon}{\kern0pt}{\isacharcolon}{\kern0pt}\ {\isachardoublequoteopen}{\isacharbrackleft}{\kern0pt}Car{\isadigit{1}}{\isacharcomma}{\kern0pt}\ Car{\isadigit{2}}{\isacharbrackright}{\kern0pt}\ {\isasymRightarrow}\ Boolean{\isachardoublequoteclose}\ {\isacharparenleft}{\kern0pt}\isakeywordTWO{infixl}\ {\isachardoublequoteopen}{\isasymsim}\isactrlsub c\isactrlsub a\isactrlsub r{\isachardoublequoteclose}\ {\isadigit{1}}{\isadigit{0}}{\isadigit{0}}{\isacharparenright}{\kern0pt}\ \isakeywordTWO{where}\isanewline}%
\SNIP{definition:squigglecar-1}{%
\ \ {\isacharbrackleft}{\kern0pt}code{\isacharunderscore}{\kern0pt}unfold{\isacharbrackright}{\kern0pt}{\isacharcolon}{\kern0pt}\ {\isachardoublequoteopen}a\ {\isasymsim}\isactrlsub c\isactrlsub a\isactrlsub r\ b\ {\isasymequiv}\ {\isacharparenleft}{\kern0pt}{\isasymlambda}\ {\isasymtau}\ {\isacharcolon}{\kern0pt}{\isacharcolon}{\kern0pt}\ {\isasymAA}\ st{\isachardot}{\kern0pt}\isanewline}%
\SNIP{definition:squigglecar-2}{%
\ \ \ \ \ \ \ \ \ \ \ \ \ \ \ \ \ \ \ \ \ \ {\isasymlfloor}{\isasymlfloor}\ {\isacharparenleft}{\kern0pt}{\isasymlceil}{\isasymlceil}a\ {\isasymtau}{\isasymrceil}{\isasymrceil}{\isacharcomma}{\kern0pt}\ {\isasymlceil}{\isasymlceil}b\ {\isasymtau}{\isasymrceil}{\isasymrceil}{\isacharparenright}{\kern0pt}\ {\isasymin}\ correspondences\isactrlsub c\isactrlsub a\isactrlsub r\ {\isasymrfloor}{\isasymrfloor}{\isacharparenright}{\kern0pt}{\isachardoublequoteclose}}%
\SNIP{definition:squigglemb-0}{%
\setisabellecontext{Example{\isacharunderscore}{\kern0pt}Three}%
\isakeywordONE{definition}\isamarkupfalse%
\ squiggle\isactrlsub m\isactrlsub b\ {\isacharcolon}{\kern0pt}{\isacharcolon}{\kern0pt}\ {\isachardoublequoteopen}{\isacharbrackleft}{\kern0pt}MessageBus{\isadigit{1}}{\isacharcomma}{\kern0pt}\ MessageBus{\isadigit{2}}{\isacharbrackright}{\kern0pt}\ {\isasymRightarrow}\ Boolean{\isachardoublequoteclose}\ {\isacharparenleft}{\kern0pt}\isakeywordTWO{infixl}\ {\isachardoublequoteopen}{\isasymsim}\isactrlsub m\isactrlsub b{\isachardoublequoteclose}\ {\isadigit{1}}{\isadigit{0}}{\isadigit{0}}{\isacharparenright}{\kern0pt}\ \isakeywordTWO{where}\isanewline}%
\SNIP{definition:squigglemb-1}{%
\ \ {\isacharbrackleft}{\kern0pt}code{\isacharunderscore}{\kern0pt}unfold{\isacharbrackright}{\kern0pt}{\isacharcolon}{\kern0pt}\ {\isachardoublequoteopen}a\ {\isasymsim}\isactrlsub m\isactrlsub b\ b\ {\isasymequiv}\ {\isacharparenleft}{\kern0pt}{\isasymlambda}\ {\isasymtau}\ {\isacharcolon}{\kern0pt}{\isacharcolon}{\kern0pt}\ {\isasymAA}\ st{\isachardot}{\kern0pt}\ {\isasymlfloor}{\isasymlfloor}\ {\isacharparenleft}{\kern0pt}{\isasymlceil}{\isasymlceil}a\ {\isasymtau}{\isasymrceil}{\isasymrceil}{\isacharcomma}{\kern0pt}\ {\isasymlceil}{\isasymlceil}b\ {\isasymtau}{\isasymrceil}{\isasymrceil}{\isacharparenright}{\kern0pt}\ {\isasymin}\ {\isasymsim}\isactrlsub m\isactrlsub b\ {\isasymrfloor}{\isasymrfloor}{\isacharparenright}{\kern0pt}{\isachardoublequoteclose}}%
\SNIP{overloading:squiggle-0}{%
\setisabellecontext{Example{\isacharunderscore}{\kern0pt}Three}%
\isakeywordONE{overloading}\isamarkupfalse%
\ squiggle\ {\isasymequiv}\ {\isachardoublequoteopen}squiggle\ {\isacharcolon}{\kern0pt}{\isacharcolon}{\kern0pt}\ {\isacharbrackleft}{\kern0pt}Car{\isadigit{1}}{\isacharcomma}{\kern0pt}\ Car{\isadigit{2}}{\isacharbrackright}{\kern0pt}\ {\isasymRightarrow}\ Boolean{\isachardoublequoteclose}\isanewline}%
\SNIP{overloading:squiggle-1}{%
\isakeywordTWO{begin}}%
\SNIP{definition:squigglecar-0}{%
\setisabellecontext{Example{\isacharunderscore}{\kern0pt}Three}%
\isakeywordONE{definition}\isamarkupfalse%
\ squiggle\isactrlsub c\isactrlsub a\isactrlsub r\ {\isacharbrackleft}{\kern0pt}code{\isacharunderscore}{\kern0pt}unfold{\isacharbrackright}{\kern0pt}{\isacharcolon}{\kern0pt}\ {\isachardoublequoteopen}{\isacharparenleft}{\kern0pt}a{\isacharcolon}{\kern0pt}{\isacharcolon}{\kern0pt}Car{\isadigit{1}}{\isacharparenright}{\kern0pt}\ {\isasymsim}\ {\isacharparenleft}{\kern0pt}b{\isacharcolon}{\kern0pt}{\isacharcolon}{\kern0pt}Car{\isadigit{2}}{\isacharparenright}{\kern0pt}\ {\isasymequiv}\ a\ {\isasymsim}\isactrlsub c\isactrlsub a\isactrlsub r\ b{\isachardoublequoteclose}}%
\SNIP{end:fd3851-0}{%
\setisabellecontext{Example{\isacharunderscore}{\kern0pt}Three}%
\isakeywordTWO{end}\isamarkupfalse%
}%
\SNIP{overloading:squiggle-0}{%
\setisabellecontext{Example{\isacharunderscore}{\kern0pt}Three}%
\isakeywordONE{overloading}\isamarkupfalse%
\ squiggle\ {\isasymequiv}\ {\isachardoublequoteopen}squiggle\ {\isacharcolon}{\kern0pt}{\isacharcolon}{\kern0pt}\ {\isacharbrackleft}{\kern0pt}MessageBus{\isadigit{1}}{\isacharcomma}{\kern0pt}\ MessageBus{\isadigit{2}}{\isacharbrackright}{\kern0pt}\ {\isasymRightarrow}\ Boolean{\isachardoublequoteclose}\isanewline}%
\SNIP{overloading:squiggle-1}{%
\isakeywordTWO{begin}}%
\SNIP{definition:squigglemb-0}{%
\setisabellecontext{Example{\isacharunderscore}{\kern0pt}Three}%
\isakeywordONE{definition}\isamarkupfalse%
\ squiggle\isactrlsub m\isactrlsub b{\isacharbrackleft}{\kern0pt}code{\isacharunderscore}{\kern0pt}unfold{\isacharbrackright}{\kern0pt}{\isacharcolon}{\kern0pt}\isanewline}%
\SNIP{definition:squigglemb-1}{%
\ \ \ \ {\isachardoublequoteopen}{\isacharparenleft}{\kern0pt}a{\isacharcolon}{\kern0pt}{\isacharcolon}{\kern0pt}MessageBus{\isadigit{1}}{\isacharparenright}{\kern0pt}\ {\isasymsim}\ {\isacharparenleft}{\kern0pt}b{\isacharcolon}{\kern0pt}{\isacharcolon}{\kern0pt}MessageBus{\isadigit{2}}{\isacharparenright}{\kern0pt}\ {\isasymequiv}\ a\ {\isasymsim}\isactrlsub m\isactrlsub b\ b{\isachardoublequoteclose}}%
\SNIP{end:fd3851-0}{%
\setisabellecontext{Example{\isacharunderscore}{\kern0pt}Three}%
\isakeywordTWO{end}\isamarkupfalse%
}%
\SNIP{text:75caa8-0}{%
\setisabellecontext{Example{\isacharunderscore}{\kern0pt}Three}%
Squiggle behaves as expected\isamarkuptrue%
}%
\SNIP{Assert:cc3d78-0}{%
\setisabellecontext{Example{\isacharunderscore}{\kern0pt}Three}%
\isakeywordONE{Assert}\isamarkupfalse%
\ {\isachardoublequoteopen}{\isasymAnd}\ {\isasymsigma}{\isacharprime}{\kern0pt}{\isacharcolon}{\kern0pt}{\isacharcolon}{\kern0pt}\ {\isasymAA}\ state{\isachardot}{\kern0pt}\ {\isacharparenleft}{\kern0pt}{\isasymsigma}{\isacharprime}{\kern0pt}{\isacharcomma}{\kern0pt}\ {\isasymsigma}{\isacharparenright}{\kern0pt}\ {\isasymTurnstile}\ x\isactrlsub c\isactrlsub a\isactrlsub r\isactrlsub {\isadigit{1}}\isactrlsub {\isacharunderscore}{\kern0pt}\isactrlsub {\isadigit{1}}\ {\isasymsim}\ x\isactrlsub c\isactrlsub a\isactrlsub r\isactrlsub {\isadigit{2}}\isactrlsub {\isacharunderscore}{\kern0pt}\isactrlsub {\isadigit{1}}{\isachardoublequoteclose}}%
\SNIP{Assert:bd078c-0}{%
\setisabellecontext{Example{\isacharunderscore}{\kern0pt}Three}%
\isakeywordONE{Assert}\isamarkupfalse%
\ {\isachardoublequoteopen}{\isasymAnd}\ {\isasymsigma}{\isacharprime}{\kern0pt}{\isacharcolon}{\kern0pt}{\isacharcolon}{\kern0pt}\ {\isasymAA}\ state{\isachardot}{\kern0pt}\ {\isacharparenleft}{\kern0pt}{\isasymsigma}{\isacharcomma}{\kern0pt}\ {\isasymsigma}{\isacharprime}{\kern0pt}{\isacharparenright}{\kern0pt}\ {\isasymTurnstile}\ x\isactrlsub c\isactrlsub a\isactrlsub r\isactrlsub {\isadigit{1}}\isactrlsub {\isacharunderscore}{\kern0pt}\isactrlsub {\isadigit{1}}\ {\isasymsim}\ x\isactrlsub c\isactrlsub a\isactrlsub r\isactrlsub {\isadigit{2}}\isactrlsub {\isacharunderscore}{\kern0pt}\isactrlsub {\isadigit{1}}{\isachardoublequoteclose}}%
\SNIP{Assert:2b4cf5-0}{%
\setisabellecontext{Example{\isacharunderscore}{\kern0pt}Three}%
\isakeywordONE{Assert}\isamarkupfalse%
\ {\isachardoublequoteopen}{\isasymAnd}\ {\isasymsigma}{\isacharprime}{\kern0pt}{\isacharcolon}{\kern0pt}{\isacharcolon}{\kern0pt}\ {\isasymAA}\ state{\isachardot}{\kern0pt}\ {\isacharparenleft}{\kern0pt}{\isasymsigma}{\isacharprime}{\kern0pt}{\isacharcomma}{\kern0pt}\ {\isasymsigma}{\isacharparenright}{\kern0pt}\ {\isasymTurnstile}\ x\isactrlsub c\isactrlsub a\isactrlsub r\isactrlsub {\isadigit{1}}\isactrlsub {\isacharunderscore}{\kern0pt}\isactrlsub {\isadigit{2}}\ {\isasymsim}\ x\isactrlsub c\isactrlsub a\isactrlsub r\isactrlsub {\isadigit{2}}\isactrlsub {\isacharunderscore}{\kern0pt}\isactrlsub {\isadigit{2}}{\isachardoublequoteclose}}%
\SNIP{Assert:753cef-0}{%
\setisabellecontext{Example{\isacharunderscore}{\kern0pt}Three}%
\isakeywordONE{Assert}\isamarkupfalse%
\ {\isachardoublequoteopen}{\isasymAnd}\ {\isasymsigma}{\isacharprime}{\kern0pt}{\isacharcolon}{\kern0pt}{\isacharcolon}{\kern0pt}\ {\isasymAA}\ state{\isachardot}{\kern0pt}\ {\isacharparenleft}{\kern0pt}{\isasymsigma}{\isacharcomma}{\kern0pt}\ {\isasymsigma}{\isacharprime}{\kern0pt}{\isacharparenright}{\kern0pt}\ {\isasymTurnstile}\ x\isactrlsub c\isactrlsub a\isactrlsub r\isactrlsub {\isadigit{1}}\isactrlsub {\isacharunderscore}{\kern0pt}\isactrlsub {\isadigit{2}}\ {\isasymsim}\ x\isactrlsub c\isactrlsub a\isactrlsub r\isactrlsub {\isadigit{2}}\isactrlsub {\isacharunderscore}{\kern0pt}\isactrlsub {\isadigit{2}}{\isachardoublequoteclose}}%
\SNIP{Assert:9dd874-0}{%
\setisabellecontext{Example{\isacharunderscore}{\kern0pt}Three}%
\isakeywordONE{Assert}\isamarkupfalse%
\ {\isachardoublequoteopen}{\isasymAnd}\ {\isasymsigma}{\isacharprime}{\kern0pt}{\isacharcolon}{\kern0pt}{\isacharcolon}{\kern0pt}\ {\isasymAA}\ state{\isachardot}{\kern0pt}\ {\isacharparenleft}{\kern0pt}{\isasymsigma}{\isacharprime}{\kern0pt}{\isacharcomma}{\kern0pt}\ {\isasymsigma}{\isacharparenright}{\kern0pt}\ {\isasymTurnstile}\ not\ {\isacharparenleft}{\kern0pt}x\isactrlsub c\isactrlsub a\isactrlsub r\isactrlsub {\isadigit{1}}\isactrlsub {\isacharunderscore}{\kern0pt}\isactrlsub {\isadigit{1}}\ {\isasymsim}\ x\isactrlsub c\isactrlsub a\isactrlsub r\isactrlsub {\isadigit{2}}\isactrlsub {\isacharunderscore}{\kern0pt}\isactrlsub {\isadigit{2}}{\isacharparenright}{\kern0pt}{\isachardoublequoteclose}}%
\SNIP{Assert:d22fc0-0}{%
\setisabellecontext{Example{\isacharunderscore}{\kern0pt}Three}%
\isakeywordONE{Assert}\isamarkupfalse%
\ {\isachardoublequoteopen}{\isasymAnd}\ {\isasymsigma}{\isacharprime}{\kern0pt}{\isacharcolon}{\kern0pt}{\isacharcolon}{\kern0pt}\ {\isasymAA}\ state{\isachardot}{\kern0pt}\ {\isacharparenleft}{\kern0pt}{\isasymsigma}{\isacharcomma}{\kern0pt}\ {\isasymsigma}{\isacharprime}{\kern0pt}{\isacharparenright}{\kern0pt}\ {\isasymTurnstile}\ not\ {\isacharparenleft}{\kern0pt}x\isactrlsub c\isactrlsub a\isactrlsub r\isactrlsub {\isadigit{1}}\isactrlsub {\isacharunderscore}{\kern0pt}\isactrlsub {\isadigit{1}}\ {\isasymsim}\ x\isactrlsub c\isactrlsub a\isactrlsub r\isactrlsub {\isadigit{2}}\isactrlsub {\isacharunderscore}{\kern0pt}\isactrlsub {\isadigit{2}}{\isacharparenright}{\kern0pt}{\isachardoublequoteclose}}%
\SNIP{Assert:a6e3c1-0}{%
\setisabellecontext{Example{\isacharunderscore}{\kern0pt}Three}%
\isakeywordONE{Assert}\isamarkupfalse%
\ {\isachardoublequoteopen}{\isasymAnd}\ {\isasymsigma}{\isacharprime}{\kern0pt}{\isacharcolon}{\kern0pt}{\isacharcolon}{\kern0pt}\ {\isasymAA}\ state{\isachardot}{\kern0pt}\ {\isacharparenleft}{\kern0pt}{\isasymsigma}{\isacharprime}{\kern0pt}{\isacharcomma}{\kern0pt}\ {\isasymsigma}{\isacharparenright}{\kern0pt}\ {\isasymTurnstile}\ not\ {\isacharparenleft}{\kern0pt}x\isactrlsub c\isactrlsub a\isactrlsub r\isactrlsub {\isadigit{1}}\isactrlsub {\isacharunderscore}{\kern0pt}\isactrlsub {\isadigit{2}}\ {\isasymsim}\ x\isactrlsub c\isactrlsub a\isactrlsub r\isactrlsub {\isadigit{2}}\isactrlsub {\isacharunderscore}{\kern0pt}\isactrlsub {\isadigit{1}}{\isacharparenright}{\kern0pt}{\isachardoublequoteclose}}%
\SNIP{Assert:7cbfe5-0}{%
\setisabellecontext{Example{\isacharunderscore}{\kern0pt}Three}%
\isakeywordONE{Assert}\isamarkupfalse%
\ {\isachardoublequoteopen}{\isasymAnd}\ {\isasymsigma}{\isacharprime}{\kern0pt}{\isacharcolon}{\kern0pt}{\isacharcolon}{\kern0pt}\ {\isasymAA}\ state{\isachardot}{\kern0pt}\ {\isacharparenleft}{\kern0pt}{\isasymsigma}{\isacharcomma}{\kern0pt}\ {\isasymsigma}{\isacharprime}{\kern0pt}{\isacharparenright}{\kern0pt}\ {\isasymTurnstile}\ not\ {\isacharparenleft}{\kern0pt}x\isactrlsub c\isactrlsub a\isactrlsub r\isactrlsub {\isadigit{1}}\isactrlsub {\isacharunderscore}{\kern0pt}\isactrlsub {\isadigit{2}}\ {\isasymsim}\ x\isactrlsub c\isactrlsub a\isactrlsub r\isactrlsub {\isadigit{2}}\isactrlsub {\isacharunderscore}{\kern0pt}\isactrlsub {\isadigit{1}}{\isacharparenright}{\kern0pt}{\isachardoublequoteclose}}%
\SNIP{subsection:Invariant-0}{%
\setisabellecontext{Example{\isacharunderscore}{\kern0pt}Three}%
\isadelimdocument
\endisadelimdocument
\isatagdocument
Invariant\isamarkuptrue%
\endisatagdocument
\isadelimdocument
\endisadelimdocument
}%
\SNIP{text:245fee-0}{%
\setisabellecontext{Example{\isacharunderscore}{\kern0pt}Three}%
The following concerns Figure 6 captioned
    The\ \emph{MessageBus}\ is\ modeled\ explicitly{\isacharcomma}{\kern0pt}\ as\ it\ is\ too\ complex\ to\ be\ described\ by\ a\ simple\ type\ like\ String\ {\isacharparenleft}{\kern0pt}{\isadigit{1}}{\isacharminus}{\kern0pt}n\ on\ model{\isacharparenright}{\kern0pt}.\isamarkuptrue%
}%
\SNIP{text:7c1bf1-0}{%
\setisabellecontext{Example{\isacharunderscore}{\kern0pt}Three}%

\begin{lstlisting}[language=myOCL, mathescape, caption={\mapping{1}{n} consisteny specification}]
context manufacturer::MessageBus
inv: let mb:Supplier::MessageBus
    = self.select($\sim$) in mb.ecu
    -> forAll(e|e.prot = self.prot)
\end{lstlisting}
\isamarkuptrue%
}%
\SNIP{definition:One-to-Ninv-0}{%
\setisabellecontext{Example{\isacharunderscore}{\kern0pt}Three}%
\isakeywordONE{definition}\isamarkupfalse%
\ One{\isacharunderscore}{\kern0pt}to{\isacharunderscore}{\kern0pt}N\isactrlsub i\isactrlsub n\isactrlsub v\ {\isacharcolon}{\kern0pt}{\isacharcolon}{\kern0pt}\ {\isachardoublequoteopen}MessageBus{\isadigit{1}}\ {\isasymRightarrow}\ Boolean{\isachardoublequoteclose}\ \isakeywordTWO{where}\isanewline}%
\SNIP{definition:One-to-Ninv-1}{%
\ \ {\isachardoublequoteopen}One{\isacharunderscore}{\kern0pt}to{\isacharunderscore}{\kern0pt}N\isactrlsub i\isactrlsub n\isactrlsub v\ {\isacharparenleft}{\kern0pt}self{\isacharparenright}{\kern0pt}\ {\isasymequiv}\ \isanewline}%
\SNIP{definition:One-to-Ninv-2}{%
\ \ \ \ let\ mb\ {\isacharequal}{\kern0pt}\ MessageBus{\isadigit{2}}\ {\isachardot}{\kern0pt}allInstances{\isacharparenleft}{\kern0pt}{\isacharparenright}{\kern0pt}\isanewline}%
\SNIP{definition:One-to-Ninv-3}{%
\ \ \ \ \ \ \ \ \ \ \ \ \ \ {\isacharminus}{\kern0pt}{\isachargreater}{\kern0pt}select\isactrlsub S\isactrlsub e\isactrlsub t{\isacharparenleft}{\kern0pt}m{\isacharbar}{\kern0pt}\ self\ {\isasymsim}\ m{\isacharparenright}{\kern0pt}\isanewline}%
\SNIP{definition:One-to-Ninv-4}{%
\ \ \ \ \ \ \ \ \ \ \ \ \ \ {\isacharminus}{\kern0pt}{\isachargreater}{\kern0pt}asSequence\isactrlsub S\isactrlsub e\isactrlsub t{\isacharparenleft}{\kern0pt}{\isacharparenright}{\kern0pt}{\isacharminus}{\kern0pt}{\isachargreater}{\kern0pt}first\isactrlsub S\isactrlsub e\isactrlsub q{\isacharparenleft}{\kern0pt}{\isacharparenright}{\kern0pt}\isanewline}%
\SNIP{definition:One-to-Ninv-5}{%
\ \ \ \ in\ {\isacharparenleft}{\kern0pt}mb\ {\isachardot}{\kern0pt}ecu\isactrlsub M\isactrlsub e\isactrlsub s\isactrlsub s\isactrlsub a\isactrlsub g\isactrlsub e\isactrlsub B\isactrlsub u\isactrlsub s\isactrlsub {\isadigit{2}}\ {\isacharminus}{\kern0pt}{\isachargreater}{\kern0pt}forAll\isactrlsub S\isactrlsub e\isactrlsub t{\isacharparenleft}{\kern0pt}e{\isacharbar}{\kern0pt}\isanewline}%
\SNIP{definition:One-to-Ninv-6}{%
\ \ \ \ \ \ e\ {\isachardot}{\kern0pt}prot\isactrlsub E\isactrlsub C\isactrlsub U\isactrlsub {\isadigit{2}}\ {\isasymtriangleq}\ {\isacharparenleft}{\kern0pt}self\ {\isachardot}{\kern0pt}prot\isactrlsub M\isactrlsub e\isactrlsub s\isactrlsub s\isactrlsub a\isactrlsub g\isactrlsub e\isactrlsub B\isactrlsub u\isactrlsub s\isactrlsub {\isadigit{1}}{\isacharparenright}{\kern0pt}{\isacharparenright}{\kern0pt}{\isacharparenright}{\kern0pt}{\isachardoublequoteclose}}%
\SNIP{subsection:0e4a53-0}{%
\setisabellecontext{Example{\isacharunderscore}{\kern0pt}Three}%
\isadelimdocument
\endisadelimdocument
\isatagdocument
Proof Skeleton\isamarkuptrue%
\endisatagdocument
\isadelimdocument
\endisadelimdocument
}%
\SNIP{lemma:one-to-nlemma-0}{%
\setisabellecontext{Example{\isacharunderscore}{\kern0pt}Three}%
\isakeywordONE{lemma}\isamarkupfalse%
\ one{\isacharunderscore}{\kern0pt}to{\isacharunderscore}{\kern0pt}n\isactrlsub l\isactrlsub e\isactrlsub m\isactrlsub m\isactrlsub a{\isacharcolon}{\kern0pt}\isanewline}%
\SNIP{lemma:one-to-nlemma-1}{%
\ \ \isakeywordTWO{fixes}\ a\ {\isacharcolon}{\kern0pt}{\isacharcolon}{\kern0pt}\ {\isachardoublequoteopen}MessageBus{\isadigit{1}}{\isachardoublequoteclose}\isanewline}%
\SNIP{lemma:one-to-nlemma-2}{%
\ \ \isakeywordTWO{shows}\ {\isachardoublequoteopen}{\isasymtau}\ {\isasymTurnstile}\ One{\isacharunderscore}{\kern0pt}to{\isacharunderscore}{\kern0pt}N\isactrlsub i\isactrlsub n\isactrlsub v\ a{\isachardoublequoteclose}\isanewline}%
\SNIP{lemma:one-to-nlemma-3}{%
\isadelimproof
\endisadelimproof
\isatagproof
\isakeywordONE{proof}\isamarkupfalse%
\ {\isacharminus}{\kern0pt}%
\endisatagproof
\isanewline}%
\SNIP{lemma:one-to-nlemma-4}{%
\isatagproof
\ \ \isakeywordTHREE{obtain}\isamarkupfalse%
\ b\ {\isacharcolon}{\kern0pt}{\isacharcolon}{\kern0pt}\ MessageBus{\isadigit{2}}\ \isakeywordTWO{where}%
\endisatagproof
\isanewline}%
\SNIP{lemma:one-to-nlemma-5}{%
\isatagproof
\ \ \ \ {\isachardoublequoteopen}{\isasymtau}\ {\isasymTurnstile}\ {\isacharparenleft}{\kern0pt}MessageBus{\isadigit{2}}\ {\isachardot}{\kern0pt}allInstances{\isacharparenleft}{\kern0pt}{\isacharparenright}{\kern0pt}%
\endisatagproof
\isanewline}%
\SNIP{lemma:one-to-nlemma-6}{%
\isatagproof
\ \ \ \ \ \ \ \ \ \ \ \ \ \ \ {\isacharminus}{\kern0pt}{\isachargreater}{\kern0pt}includes\isactrlsub S\isactrlsub e\isactrlsub t{\isacharparenleft}{\kern0pt}b{\isacharparenright}{\kern0pt}{\isacharparenright}{\kern0pt}{\isachardoublequoteclose}\ \isakeywordTWO{and}%
\endisatagproof
\isanewline}%
\SNIP{lemma:one-to-nlemma-7}{%
\isatagproof
\ \ \ \ \ \ {\isachardoublequoteopen}{\isasymtau}\ {\isasymTurnstile}\ a\ {\isasymsim}\isactrlsub m\isactrlsub b\ b{\isachardoublequoteclose}\endisatagproof
\isadelimproof
\endisadelimproof
\isadelimproof
\endisadelimproof
\isanewline}%
\SNIP{lemma:one-to-nlemma-8}{%
\isadelimproof
\ \ \endisadelimproof
\isatagproof
\isakeywordONE{from}\isamarkupfalse%
\ {\isacartoucheopen}{\isasymtau}\ {\isasymTurnstile}\ a\ {\isasymsim}\isactrlsub m\isactrlsub b\ b{\isacartoucheclose}\ \isakeywordONE{have}\isamarkupfalse%
\ {\isachardoublequoteopen}{\isasymtau}\ {\isasymTurnstile}\ a\ {\isasymsim}\ b{\isachardoublequoteclose}\ %
\endisatagproof
\isanewline}%
\SNIP{lemma:one-to-nlemma-9}{%
\isatagproof
\ \ \ \ \isakeywordONE{by}\isamarkupfalse%
\ {\isacharparenleft}{\kern0pt}simp\ add{\isacharcolon}{\kern0pt}\ squiggle\isactrlsub m\isactrlsub b{\isacharparenright}{\kern0pt}%
\endisatagproof
\isanewline}%
\SNIP{lemma:one-to-nlemma-10}{%
\isatagproof
\ \ \isakeywordONE{moreover}\isamarkupfalse%
\ \isakeywordONE{{\isacharbraceleft}{\kern0pt}}\isamarkupfalse%
\endisatagproof
\isanewline}%
\SNIP{lemma:one-to-nlemma-11}{%
\isatagproof
\ \ \ \ \isakeywordONE{have}\isamarkupfalse%
\ {\isachardoublequoteopen}{\isasymforall}\ e{\isachardot}{\kern0pt}\ {\isacharparenleft}{\kern0pt}{\isasymtau}\ {\isasymTurnstile}\ {\isacharparenleft}{\kern0pt}b\ {\isachardot}{\kern0pt}ecu\isactrlsub M\isactrlsub e\isactrlsub s\isactrlsub s\isactrlsub a\isactrlsub g\isactrlsub e\isactrlsub B\isactrlsub u\isactrlsub s\isactrlsub {\isadigit{2}}{\isacharminus}{\kern0pt}{\isachargreater}{\kern0pt}includes\isactrlsub S\isactrlsub e\isactrlsub t{\isacharparenleft}{\kern0pt}e{\isacharparenright}{\kern0pt}{\isacharparenright}{\kern0pt}{\isacharparenright}{\kern0pt}%
\endisatagproof
\isanewline}%
\SNIP{lemma:one-to-nlemma-12}{%
\isatagproof
\ \ \ \ \ \ \ \ \ \ {\isasymlongrightarrow}\ {\isacharparenleft}{\kern0pt}{\isasymtau}\ {\isasymTurnstile}\ {\isacharparenleft}{\kern0pt}e\ {\isachardot}{\kern0pt}prot\isactrlsub E\isactrlsub C\isactrlsub U\isactrlsub {\isadigit{2}}\ {\isasymtriangleq}\ {\isacharparenleft}{\kern0pt}a\ {\isachardot}{\kern0pt}prot\isactrlsub M\isactrlsub e\isactrlsub s\isactrlsub s\isactrlsub a\isactrlsub g\isactrlsub e\isactrlsub B\isactrlsub u\isactrlsub s\isactrlsub {\isadigit{1}}{\isacharparenright}{\kern0pt}{\isacharparenright}{\kern0pt}{\isacharparenright}{\kern0pt}{\isachardoublequoteclose}\endisatagproof
\isadelimproof
\endisadelimproof
\isadelimproof
\endisadelimproof
\isanewline}%
\SNIP{lemma:one-to-nlemma-13}{%
\isadelimproof
\ \ \ \ \endisadelimproof
\isatagproof
\isakeywordONE{hence}\isamarkupfalse%
\ {\isachardoublequoteopen}{\isasymtau}\ {\isasymTurnstile}\ {\isacharparenleft}{\kern0pt}b\ {\isachardot}{\kern0pt}ecu\isactrlsub M\isactrlsub e\isactrlsub s\isactrlsub s\isactrlsub a\isactrlsub g\isactrlsub e\isactrlsub B\isactrlsub u\isactrlsub s\isactrlsub {\isadigit{2}}{\isacharminus}{\kern0pt}{\isachargreater}{\kern0pt}forAll\isactrlsub S\isactrlsub e\isactrlsub t{\isacharparenleft}{\kern0pt}e\ {\isacharbar}{\kern0pt}%
\endisatagproof
\isanewline}%
\SNIP{lemma:one-to-nlemma-14}{%
\isatagproof
\ \ \ \ \ \ \ \ \ \ \ \ \ \ e\ {\isachardot}{\kern0pt}prot\isactrlsub E\isactrlsub C\isactrlsub U\isactrlsub {\isadigit{2}}\ {\isasymtriangleq}\ {\isacharparenleft}{\kern0pt}a\ {\isachardot}{\kern0pt}prot\isactrlsub M\isactrlsub e\isactrlsub s\isactrlsub s\isactrlsub a\isactrlsub g\isactrlsub e\isactrlsub B\isactrlsub u\isactrlsub s\isactrlsub {\isadigit{1}}{\isacharparenright}{\kern0pt}{\isacharparenright}{\kern0pt}{\isacharparenright}{\kern0pt}{\isachardoublequoteclose}\endisatagproof
\isadelimproof
\endisadelimproof
\isadelimproof
\endisadelimproof
\isanewline}%
\SNIP{lemma:one-to-nlemma-15}{%
\isadelimproof
\ \ \endisadelimproof
\isatagproof
\isakeywordONE{{\isacharbraceright}{\kern0pt}}\isamarkupfalse%
\endisatagproof
\isanewline}%
\SNIP{lemma:one-to-nlemma-16}{%
\isatagproof
\ \ \isakeywordONE{ultimately}\isamarkupfalse%
\ \isakeywordTHREE{show}\isamarkupfalse%
\ {\isacharquery}{\kern0pt}thesis\endisatagproof
\isadelimproof
\endisadelimproof
\isadelimproof
\endisadelimproof
\isatagproof
\isakeywordONE{qed}\isamarkupfalse%
\endisatagproof
\isadelimproof
\endisadelimproof
}%
\SNIP{export_snippets:1ad31a-0}{%
\setisabellecontext{Example{\isacharunderscore}{\kern0pt}Three}%
\isakeywordONE{export{\isacharunderscore}{\kern0pt}snippets}\isamarkupfalse%
}%
\SNIP{end:fd3851-0}{%
\setisabellecontext{Example{\isacharunderscore}{\kern0pt}Three}%
\isadelimtheory
\endisadelimtheory
\isatagtheory
\isakeywordTWO{end}\isamarkupfalse%
\endisatagtheory
\isadelimtheory
\endisadelimtheory
}%
\SNIP{section:d5dd32-0}{%
\setisabellecontext{Brake{\isacharunderscore}{\kern0pt}System}%
\isadelimdocument
\endisadelimdocument
\isatagdocument
Brake System Model\isamarkuptrue%
\endisatagdocument
\isadelimdocument
\endisadelimdocument
}%
\SNIP{theory:Brake-System-0}{%
\setisabellecontext{Brake{\isacharunderscore}{\kern0pt}System}%
\isadelimtheory
\endisadelimtheory
\isatagtheory
\isakeywordONE{theory}\isamarkupfalse%
\ Brake{\isacharunderscore}{\kern0pt}System%
\endisatagtheory
\isanewline}%
\SNIP{theory:Brake-System-1}{%
\isatagtheory
\ \ \isakeywordTWO{imports}\ {\isachardoublequoteopen}Featherweight{\isacharunderscore}{\kern0pt}OCL{\isachardot}{\kern0pt}UML{\isacharunderscore}{\kern0pt}Main{\isachardoublequoteclose}\ Latex%
\endisatagtheory
\isanewline}%
\SNIP{theory:Brake-System-2}{%
\isatagtheory
\isakeywordTWO{begin}\endisatagtheory
\isadelimtheory
\endisadelimtheory
}%
\SNIP{text:8c061a-0}{%
\setisabellecontext{Brake{\isacharunderscore}{\kern0pt}System}%
Featherweight-OCL can only reason about one meta-model at a time.
  Hence, we will have one model containing the two classes BrakeSystem and
  Namespace, but pretend they are separate by omitting the overarching OclAny.\isamarkuptrue%
}%
\SNIP{subsection:Types-0}{%
\setisabellecontext{Brake{\isacharunderscore}{\kern0pt}System}%
\isadelimdocument
\endisadelimdocument
\isatagdocument
Types\isamarkuptrue%
\endisatagdocument
\isadelimdocument
\endisadelimdocument
}%
\SNIP{datatype:-BrakeComponent-0}{%
\setisabellecontext{Brake{\isacharunderscore}{\kern0pt}System}%
\isakeywordONE{datatype}\isamarkupfalse%
\ {\isasymT}\isactrlsub B\isactrlsub r\isactrlsub a\isactrlsub k\isactrlsub e\isactrlsub C\isactrlsub o\isactrlsub m\isactrlsub p\isactrlsub o\isactrlsub n\isactrlsub e\isactrlsub n\isactrlsub t\ {\isacharequal}{\kern0pt}\ mk\isactrlsub B\isactrlsub r\isactrlsub a\isactrlsub k\isactrlsub e\isactrlsub C\isactrlsub o\isactrlsub m\isactrlsub p\isactrlsub o\isactrlsub n\isactrlsub e\isactrlsub n\isactrlsub t\ {\isacharparenleft}{\kern0pt}brakecomponent\isactrlsub o\isactrlsub i\isactrlsub d{\isacharcolon}{\kern0pt}\ oid{\isacharparenright}{\kern0pt}\isanewline}%
\SNIP{datatype:-BrakeComponent-1}{%
\ \ {\isacharparenleft}{\kern0pt}brakecomponent\isactrlsub s\isactrlsub p\isactrlsub e\isactrlsub c\isactrlsub i\isactrlsub f\isactrlsub i\isactrlsub c\isactrlsub a\isactrlsub t\isactrlsub i\isactrlsub o\isactrlsub n\isactrlsub T\isactrlsub y\isactrlsub p\isactrlsub e{\isacharcolon}{\kern0pt}\ {\isachardoublequoteopen}string\ option{\isachardoublequoteclose}{\isacharparenright}{\kern0pt}\isanewline}%
\SNIP{datatype:-BrakeComponent-2}{%
\ \ {\isacharparenleft}{\kern0pt}brakecomponent\isactrlsub O\isactrlsub E\isactrlsub M\isactrlsub {\isacharunderscore}{\kern0pt}\isactrlsub n\isactrlsub u\isactrlsub m\isactrlsub b\isactrlsub e\isactrlsub r{\isacharcolon}{\kern0pt}\ {\isachardoublequoteopen}int\ option{\isachardoublequoteclose}{\isacharparenright}{\kern0pt}\isanewline}%
\SNIP{datatype:-BrakeComponent-3}{%
\ \ {\isacharparenleft}{\kern0pt}brakecomponent\isactrlsub f\isactrlsub i\isactrlsub t\isactrlsub t\isactrlsub i\isactrlsub n\isactrlsub g\isactrlsub P\isactrlsub o\isactrlsub s\isactrlsub i\isactrlsub t\isactrlsub i\isactrlsub o\isactrlsub n{\isacharcolon}{\kern0pt}\ {\isachardoublequoteopen}string\ option{\isachardoublequoteclose}{\isacharparenright}{\kern0pt}\isanewline}%
\SNIP{datatype:-BrakeComponent-4}{%
\ \ {\isacharparenleft}{\kern0pt}brakecomponent\isactrlsub i\isactrlsub d{\isacharcolon}{\kern0pt}\ {\isachardoublequoteopen}string\ option{\isachardoublequoteclose}{\isacharparenright}{\kern0pt}}%
\SNIP{datatype:-ABSSensor-0}{%
\setisabellecontext{Brake{\isacharunderscore}{\kern0pt}System}%
\isakeywordONE{datatype}\isamarkupfalse%
\ {\isasymT}\isactrlsub A\isactrlsub B\isactrlsub S\isactrlsub S\isactrlsub e\isactrlsub n\isactrlsub s\isactrlsub o\isactrlsub r\ {\isacharequal}{\kern0pt}\ mk\isactrlsub A\isactrlsub B\isactrlsub S\isactrlsub S\isactrlsub e\isactrlsub n\isactrlsub s\isactrlsub o\isactrlsub r\ %
\isamarkupcmt{Subclass of BrakeComponent%
}\isanewline}%
\SNIP{datatype:-ABSSensor-1}{%
\ \ {\isacharparenleft}{\kern0pt}abssensor\isactrlsub o\isactrlsub i\isactrlsub d{\isacharcolon}{\kern0pt}\ {\isachardoublequoteopen}oid{\isachardoublequoteclose}{\isacharparenright}{\kern0pt}\isanewline}%
\SNIP{datatype:-ABSSensor-2}{%
\ \ {\isacharparenleft}{\kern0pt}abssensor\isactrlsub s\isactrlsub p\isactrlsub e\isactrlsub c\isactrlsub i\isactrlsub f\isactrlsub i\isactrlsub c\isactrlsub a\isactrlsub t\isactrlsub i\isactrlsub o\isactrlsub n\isactrlsub T\isactrlsub y\isactrlsub p\isactrlsub e{\isacharcolon}{\kern0pt}\ {\isachardoublequoteopen}string\ option{\isachardoublequoteclose}{\isacharparenright}{\kern0pt}\isanewline}%
\SNIP{datatype:-ABSSensor-3}{%
\ \ {\isacharparenleft}{\kern0pt}abssensor\isactrlsub O\isactrlsub E\isactrlsub M\isactrlsub {\isacharunderscore}{\kern0pt}\isactrlsub n\isactrlsub u\isactrlsub m\isactrlsub b\isactrlsub e\isactrlsub r{\isacharcolon}{\kern0pt}\ {\isachardoublequoteopen}int\ option{\isachardoublequoteclose}{\isacharparenright}{\kern0pt}\isanewline}%
\SNIP{datatype:-ABSSensor-4}{%
\ \ {\isacharparenleft}{\kern0pt}abssensor\isactrlsub f\isactrlsub i\isactrlsub t\isactrlsub t\isactrlsub i\isactrlsub n\isactrlsub g\isactrlsub P\isactrlsub o\isactrlsub s\isactrlsub i\isactrlsub t\isactrlsub i\isactrlsub o\isactrlsub n{\isacharcolon}{\kern0pt}\ {\isachardoublequoteopen}string\ option{\isachardoublequoteclose}{\isacharparenright}{\kern0pt}\isanewline}%
\SNIP{datatype:-ABSSensor-5}{%
\ \ {\isacharparenleft}{\kern0pt}abssensor\isactrlsub i\isactrlsub d{\isacharcolon}{\kern0pt}\ {\isachardoublequoteopen}string\ option{\isachardoublequoteclose}{\isacharparenright}{\kern0pt}\isanewline}%
\SNIP{datatype:-ABSSensor-6}{%
\ \ {\isacharparenleft}{\kern0pt}abssensor\isactrlsub s\isactrlsub e\isactrlsub n\isactrlsub s\isactrlsub o\isactrlsub r\isactrlsub T\isactrlsub y\isactrlsub p\isactrlsub e{\isacharcolon}{\kern0pt}\ {\isachardoublequoteopen}string\ option{\isachardoublequoteclose}{\isacharparenright}{\kern0pt}\isanewline}%
\SNIP{datatype:-ABSSensor-7}{%
\ \ {\isacharparenleft}{\kern0pt}abssensor\isactrlsub f\isactrlsub i\isactrlsub t\isactrlsub t\isactrlsub i\isactrlsub n\isactrlsub g\isactrlsub D\isactrlsub e\isactrlsub p\isactrlsub t\isactrlsub h{\isacharcolon}{\kern0pt}\ {\isachardoublequoteopen}int\ option{\isachardoublequoteclose}{\isacharparenright}{\kern0pt}\isanewline}%
\SNIP{datatype:-ABSSensor-8}{%
\ \ {\isacharparenleft}{\kern0pt}abssensor\isactrlsub n\isactrlsub u\isactrlsub m\isactrlsub b\isactrlsub e\isactrlsub r\isactrlsub O\isactrlsub f\isactrlsub P\isactrlsub i\isactrlsub n\isactrlsub s{\isacharcolon}{\kern0pt}\ {\isachardoublequoteopen}int\ option{\isachardoublequoteclose}{\isacharparenright}{\kern0pt}\isanewline}%
\SNIP{datatype:-ABSSensor-9}{%
\ \ {\isacharparenleft}{\kern0pt}abssensor\isactrlsub l\isactrlsub e\isactrlsub n\isactrlsub g\isactrlsub t\isactrlsub h\isactrlsub I\isactrlsub n\isactrlsub M\isactrlsub M{\isacharcolon}{\kern0pt}\ {\isachardoublequoteopen}int\ option{\isachardoublequoteclose}{\isacharparenright}{\kern0pt}}%
\SNIP{datatype:-BrakeHose-0}{%
\setisabellecontext{Brake{\isacharunderscore}{\kern0pt}System}%
\isakeywordONE{datatype}\isamarkupfalse%
\ {\isasymT}\isactrlsub B\isactrlsub r\isactrlsub a\isactrlsub k\isactrlsub e\isactrlsub H\isactrlsub o\isactrlsub s\isactrlsub e\ {\isacharequal}{\kern0pt}\ mk\isactrlsub B\isactrlsub r\isactrlsub a\isactrlsub k\isactrlsub e\isactrlsub H\isactrlsub o\isactrlsub s\isactrlsub e\ %
\isamarkupcmt{Subclass of BrakeComponent%
}\isanewline}%
\SNIP{datatype:-BrakeHose-1}{%
\ \ {\isacharparenleft}{\kern0pt}brakehose\isactrlsub o\isactrlsub i\isactrlsub d{\isacharcolon}{\kern0pt}\ {\isachardoublequoteopen}oid{\isachardoublequoteclose}{\isacharparenright}{\kern0pt}\isanewline}%
\SNIP{datatype:-BrakeHose-2}{%
\ \ {\isacharparenleft}{\kern0pt}brakehose\isactrlsub s\isactrlsub p\isactrlsub e\isactrlsub c\isactrlsub i\isactrlsub f\isactrlsub i\isactrlsub c\isactrlsub a\isactrlsub t\isactrlsub i\isactrlsub o\isactrlsub n\isactrlsub T\isactrlsub y\isactrlsub p\isactrlsub e{\isacharcolon}{\kern0pt}\ {\isachardoublequoteopen}string\ option{\isachardoublequoteclose}{\isacharparenright}{\kern0pt}\isanewline}%
\SNIP{datatype:-BrakeHose-3}{%
\ \ {\isacharparenleft}{\kern0pt}brakehose\isactrlsub O\isactrlsub E\isactrlsub M\isactrlsub {\isacharunderscore}{\kern0pt}\isactrlsub n\isactrlsub u\isactrlsub m\isactrlsub b\isactrlsub e\isactrlsub r{\isacharcolon}{\kern0pt}\ {\isachardoublequoteopen}int\ option{\isachardoublequoteclose}{\isacharparenright}{\kern0pt}\isanewline}%
\SNIP{datatype:-BrakeHose-4}{%
\ \ {\isacharparenleft}{\kern0pt}brakehose\isactrlsub f\isactrlsub i\isactrlsub t\isactrlsub t\isactrlsub i\isactrlsub n\isactrlsub g\isactrlsub P\isactrlsub o\isactrlsub s\isactrlsub i\isactrlsub t\isactrlsub i\isactrlsub o\isactrlsub n{\isacharcolon}{\kern0pt}\ {\isachardoublequoteopen}string\ option{\isachardoublequoteclose}{\isacharparenright}{\kern0pt}\isanewline}%
\SNIP{datatype:-BrakeHose-5}{%
\ \ {\isacharparenleft}{\kern0pt}brakehose\isactrlsub i\isactrlsub d{\isacharcolon}{\kern0pt}\ {\isachardoublequoteopen}string\ option{\isachardoublequoteclose}{\isacharparenright}{\kern0pt}\isanewline}%
\SNIP{datatype:-BrakeHose-6}{%
\ \ {\isacharparenleft}{\kern0pt}brakehose\isactrlsub t\isactrlsub h\isactrlsub r\isactrlsub e\isactrlsub a\isactrlsub d\isactrlsub S\isactrlsub i\isactrlsub z\isactrlsub e\isactrlsub {\isadigit{1}}{\isacharcolon}{\kern0pt}\ {\isachardoublequoteopen}string\ option{\isachardoublequoteclose}{\isacharparenright}{\kern0pt}\isanewline}%
\SNIP{datatype:-BrakeHose-7}{%
\ \ {\isacharparenleft}{\kern0pt}brakehose\isactrlsub t\isactrlsub h\isactrlsub r\isactrlsub e\isactrlsub a\isactrlsub d\isactrlsub S\isactrlsub i\isactrlsub z\isactrlsub e\isactrlsub {\isadigit{2}}{\isacharcolon}{\kern0pt}\ {\isachardoublequoteopen}string\ option{\isachardoublequoteclose}{\isacharparenright}{\kern0pt}\isanewline}%
\SNIP{datatype:-BrakeHose-8}{%
\ \ {\isacharparenleft}{\kern0pt}brakehose\isactrlsub l\isactrlsub e\isactrlsub n\isactrlsub g\isactrlsub t\isactrlsub h\isactrlsub I\isactrlsub n\isactrlsub M\isactrlsub M{\isacharcolon}{\kern0pt}\ {\isachardoublequoteopen}int\ option{\isachardoublequoteclose}{\isacharparenright}{\kern0pt}}%
\SNIP{datatype:-BrakeDisk-0}{%
\setisabellecontext{Brake{\isacharunderscore}{\kern0pt}System}%
\isakeywordONE{datatype}\isamarkupfalse%
\ {\isasymT}\isactrlsub B\isactrlsub r\isactrlsub a\isactrlsub k\isactrlsub e\isactrlsub D\isactrlsub i\isactrlsub s\isactrlsub k\ {\isacharequal}{\kern0pt}\ mk\isactrlsub B\isactrlsub r\isactrlsub a\isactrlsub k\isactrlsub e\isactrlsub D\isactrlsub i\isactrlsub s\isactrlsub k\ %
\isamarkupcmt{Subclass of BrakeComponent%
}\isanewline}%
\SNIP{datatype:-BrakeDisk-1}{%
\ \ {\isacharparenleft}{\kern0pt}brakedisk\isactrlsub o\isactrlsub i\isactrlsub d{\isacharcolon}{\kern0pt}\ {\isachardoublequoteopen}oid{\isachardoublequoteclose}{\isacharparenright}{\kern0pt}\isanewline}%
\SNIP{datatype:-BrakeDisk-2}{%
\ \ {\isacharparenleft}{\kern0pt}brakedisk\isactrlsub s\isactrlsub p\isactrlsub e\isactrlsub c\isactrlsub i\isactrlsub f\isactrlsub i\isactrlsub c\isactrlsub a\isactrlsub t\isactrlsub i\isactrlsub o\isactrlsub n\isactrlsub T\isactrlsub y\isactrlsub p\isactrlsub e{\isacharcolon}{\kern0pt}\ {\isachardoublequoteopen}string\ option{\isachardoublequoteclose}{\isacharparenright}{\kern0pt}\isanewline}%
\SNIP{datatype:-BrakeDisk-3}{%
\ \ {\isacharparenleft}{\kern0pt}brakedisk\isactrlsub O\isactrlsub E\isactrlsub M\isactrlsub {\isacharunderscore}{\kern0pt}\isactrlsub n\isactrlsub u\isactrlsub m\isactrlsub b\isactrlsub e\isactrlsub r{\isacharcolon}{\kern0pt}\ {\isachardoublequoteopen}int\ option{\isachardoublequoteclose}{\isacharparenright}{\kern0pt}\isanewline}%
\SNIP{datatype:-BrakeDisk-4}{%
\ \ {\isacharparenleft}{\kern0pt}brakedisk\isactrlsub f\isactrlsub i\isactrlsub t\isactrlsub t\isactrlsub i\isactrlsub n\isactrlsub g\isactrlsub P\isactrlsub o\isactrlsub s\isactrlsub i\isactrlsub t\isactrlsub i\isactrlsub o\isactrlsub n{\isacharcolon}{\kern0pt}\ {\isachardoublequoteopen}string\ option{\isachardoublequoteclose}{\isacharparenright}{\kern0pt}\isanewline}%
\SNIP{datatype:-BrakeDisk-5}{%
\ \ {\isacharparenleft}{\kern0pt}brakedisk\isactrlsub i\isactrlsub d{\isacharcolon}{\kern0pt}\ {\isachardoublequoteopen}string\ option{\isachardoublequoteclose}{\isacharparenright}{\kern0pt}\isanewline}%
\SNIP{datatype:-BrakeDisk-6}{%
\ \ {\isacharparenleft}{\kern0pt}brakedisk\isactrlsub d\isactrlsub i\isactrlsub a\isactrlsub m\isactrlsub e\isactrlsub t\isactrlsub e\isactrlsub r\isactrlsub I\isactrlsub n\isactrlsub M\isactrlsub M{\isacharcolon}{\kern0pt}\ {\isachardoublequoteopen}int\ option{\isachardoublequoteclose}{\isacharparenright}{\kern0pt}\isanewline}%
\SNIP{datatype:-BrakeDisk-7}{%
\ \ {\isacharparenleft}{\kern0pt}brakedisk\isactrlsub c\isactrlsub e\isactrlsub n\isactrlsub t\isactrlsub e\isactrlsub r\isactrlsub i\isactrlsub n\isactrlsub g\isactrlsub D\isactrlsub i\isactrlsub a\isactrlsub m\isactrlsub e\isactrlsub t\isactrlsub e\isactrlsub r\isactrlsub I\isactrlsub n\isactrlsub M\isactrlsub M{\isacharcolon}{\kern0pt}\ {\isachardoublequoteopen}int\ option{\isachardoublequoteclose}{\isacharparenright}{\kern0pt}\isanewline}%
\SNIP{datatype:-BrakeDisk-8}{%
\ \ {\isacharparenleft}{\kern0pt}brakedisk\isactrlsub r\isactrlsub i\isactrlsub m\isactrlsub H\isactrlsub o\isactrlsub l\isactrlsub e\isactrlsub N\isactrlsub u\isactrlsub m\isactrlsub b\isactrlsub e\isactrlsub r{\isacharcolon}{\kern0pt}\ {\isachardoublequoteopen}int\ option{\isachardoublequoteclose}{\isacharparenright}{\kern0pt}\isanewline}%
\SNIP{datatype:-BrakeDisk-9}{%
\ \ {\isacharparenleft}{\kern0pt}brakedisk\isactrlsub h\isactrlsub o\isactrlsub l\isactrlsub e\isactrlsub A\isactrlsub r\isactrlsub r\isactrlsub a\isactrlsub n\isactrlsub g\isactrlsub e\isactrlsub m\isactrlsub e\isactrlsub n\isactrlsub t\isactrlsub N\isactrlsub u\isactrlsub m\isactrlsub b\isactrlsub e\isactrlsub r{\isacharcolon}{\kern0pt}\ {\isachardoublequoteopen}int\ option{\isachardoublequoteclose}{\isacharparenright}{\kern0pt}\isanewline}%
\SNIP{datatype:-BrakeDisk-10}{%
\ \ {\isacharparenleft}{\kern0pt}brakedisk\isactrlsub b\isactrlsub o\isactrlsub l\isactrlsub t\isactrlsub H\isactrlsub o\isactrlsub l\isactrlsub e\isactrlsub C\isactrlsub i\isactrlsub r\isactrlsub c\isactrlsub l\isactrlsub e\isactrlsub I\isactrlsub n\isactrlsub M\isactrlsub M{\isacharcolon}{\kern0pt}\ {\isachardoublequoteopen}int\ option{\isachardoublequoteclose}{\isacharparenright}{\kern0pt}\isanewline}%
\SNIP{datatype:-BrakeDisk-11}{%
\ \ {\isacharparenleft}{\kern0pt}brakedisk\isactrlsub b\isactrlsub r\isactrlsub a\isactrlsub k\isactrlsub e\isactrlsub D\isactrlsub i\isactrlsub s\isactrlsub k\isactrlsub T\isactrlsub h\isactrlsub i\isactrlsub c\isactrlsub k\isactrlsub n\isactrlsub e\isactrlsub s\isactrlsub s\isactrlsub I\isactrlsub n\isactrlsub M\isactrlsub M{\isacharcolon}{\kern0pt}\ {\isachardoublequoteopen}int\ option{\isachardoublequoteclose}{\isacharparenright}{\kern0pt}\isanewline}%
\SNIP{datatype:-BrakeDisk-12}{%
\ \ {\isacharparenleft}{\kern0pt}brakedisk\isactrlsub m\isactrlsub i\isactrlsub n\isactrlsub i\isactrlsub m\isactrlsub u\isactrlsub m\isactrlsub T\isactrlsub h\isactrlsub i\isactrlsub c\isactrlsub k\isactrlsub n\isactrlsub e\isactrlsub s\isactrlsub s\isactrlsub I\isactrlsub n\isactrlsub M\isactrlsub M{\isacharcolon}{\kern0pt}\ {\isachardoublequoteopen}int\ option{\isachardoublequoteclose}{\isacharparenright}{\kern0pt}\isanewline}%
\SNIP{datatype:-BrakeDisk-13}{%
\ \ {\isacharparenleft}{\kern0pt}brakedisk\isactrlsub v\isactrlsub e\isactrlsub n\isactrlsub t\isactrlsub i\isactrlsub l\isactrlsub a\isactrlsub t\isactrlsub e\isactrlsub d{\isacharcolon}{\kern0pt}\ {\isachardoublequoteopen}bool\ option{\isachardoublequoteclose}{\isacharparenright}{\kern0pt}}%
\SNIP{datatype:-BrakePad-0}{%
\setisabellecontext{Brake{\isacharunderscore}{\kern0pt}System}%
\isakeywordONE{datatype}\isamarkupfalse%
\ {\isasymT}\isactrlsub B\isactrlsub r\isactrlsub a\isactrlsub k\isactrlsub e\isactrlsub P\isactrlsub a\isactrlsub d\ {\isacharequal}{\kern0pt}\ mk\isactrlsub B\isactrlsub r\isactrlsub a\isactrlsub k\isactrlsub e\isactrlsub P\isactrlsub a\isactrlsub d\ %
\isamarkupcmt{Subclass of BrakeComponent%
}\isanewline}%
\SNIP{datatype:-BrakePad-1}{%
\ \ {\isacharparenleft}{\kern0pt}brakepad\isactrlsub o\isactrlsub i\isactrlsub d{\isacharcolon}{\kern0pt}\ {\isachardoublequoteopen}oid{\isachardoublequoteclose}{\isacharparenright}{\kern0pt}\isanewline}%
\SNIP{datatype:-BrakePad-2}{%
\ \ {\isacharparenleft}{\kern0pt}brakepad\isactrlsub s\isactrlsub p\isactrlsub e\isactrlsub c\isactrlsub i\isactrlsub f\isactrlsub i\isactrlsub c\isactrlsub a\isactrlsub t\isactrlsub i\isactrlsub o\isactrlsub n\isactrlsub T\isactrlsub y\isactrlsub p\isactrlsub e{\isacharcolon}{\kern0pt}\ {\isachardoublequoteopen}string\ option{\isachardoublequoteclose}{\isacharparenright}{\kern0pt}\isanewline}%
\SNIP{datatype:-BrakePad-3}{%
\ \ {\isacharparenleft}{\kern0pt}brakepad\isactrlsub O\isactrlsub E\isactrlsub M\isactrlsub {\isacharunderscore}{\kern0pt}\isactrlsub n\isactrlsub u\isactrlsub m\isactrlsub b\isactrlsub e\isactrlsub r{\isacharcolon}{\kern0pt}\ {\isachardoublequoteopen}int\ option{\isachardoublequoteclose}{\isacharparenright}{\kern0pt}\isanewline}%
\SNIP{datatype:-BrakePad-4}{%
\ \ {\isacharparenleft}{\kern0pt}brakepad\isactrlsub f\isactrlsub i\isactrlsub t\isactrlsub t\isactrlsub i\isactrlsub n\isactrlsub g\isactrlsub P\isactrlsub o\isactrlsub s\isactrlsub i\isactrlsub t\isactrlsub i\isactrlsub o\isactrlsub n{\isacharcolon}{\kern0pt}\ {\isachardoublequoteopen}string\ option{\isachardoublequoteclose}{\isacharparenright}{\kern0pt}\isanewline}%
\SNIP{datatype:-BrakePad-5}{%
\ \ {\isacharparenleft}{\kern0pt}brakepad\isactrlsub i\isactrlsub d{\isacharcolon}{\kern0pt}\ {\isachardoublequoteopen}string\ option{\isachardoublequoteclose}{\isacharparenright}{\kern0pt}\isanewline}%
\SNIP{datatype:-BrakePad-6}{%
\ \ {\isacharparenleft}{\kern0pt}brakepad\isactrlsub w\isactrlsub e\isactrlsub a\isactrlsub r\isactrlsub W\isactrlsub a\isactrlsub r\isactrlsub n\isactrlsub i\isactrlsub n\isactrlsub g{\isacharcolon}{\kern0pt}\ {\isachardoublequoteopen}bool\ option{\isachardoublequoteclose}{\isacharparenright}{\kern0pt}\isanewline}%
\SNIP{datatype:-BrakePad-7}{%
\ \ {\isacharparenleft}{\kern0pt}brakepad\isactrlsub h\isactrlsub e\isactrlsub i\isactrlsub g\isactrlsub h\isactrlsub t\isactrlsub I\isactrlsub n\isactrlsub M\isactrlsub M{\isacharcolon}{\kern0pt}\ {\isachardoublequoteopen}int\ option{\isachardoublequoteclose}{\isacharparenright}{\kern0pt}\isanewline}%
\SNIP{datatype:-BrakePad-8}{%
\ \ {\isacharparenleft}{\kern0pt}brakepad\isactrlsub w\isactrlsub i\isactrlsub d\isactrlsub t\isactrlsub h\isactrlsub I\isactrlsub n\isactrlsub M\isactrlsub M{\isacharcolon}{\kern0pt}\ {\isachardoublequoteopen}int\ option{\isachardoublequoteclose}{\isacharparenright}{\kern0pt}\isanewline}%
\SNIP{datatype:-BrakePad-9}{%
\ \ {\isacharparenleft}{\kern0pt}brakepad\isactrlsub t\isactrlsub h\isactrlsub i\isactrlsub c\isactrlsub k\isactrlsub n\isactrlsub e\isactrlsub s\isactrlsub s\isactrlsub I\isactrlsub n\isactrlsub M\isactrlsub M{\isacharcolon}{\kern0pt}\ {\isachardoublequoteopen}int\ option{\isachardoublequoteclose}{\isacharparenright}{\kern0pt}}%
\SNIP{datatype:-BrakeCaliper-0}{%
\setisabellecontext{Brake{\isacharunderscore}{\kern0pt}System}%
\isakeywordONE{datatype}\isamarkupfalse%
\ {\isasymT}\isactrlsub B\isactrlsub r\isactrlsub a\isactrlsub k\isactrlsub e\isactrlsub C\isactrlsub a\isactrlsub l\isactrlsub i\isactrlsub p\isactrlsub e\isactrlsub r\ {\isacharequal}{\kern0pt}\ mk\isactrlsub B\isactrlsub r\isactrlsub a\isactrlsub k\isactrlsub e\isactrlsub C\isactrlsub a\isactrlsub l\isactrlsub i\isactrlsub p\isactrlsub e\isactrlsub r\ %
\isamarkupcmt{Subclass of BrakeComponent%
}\isanewline}%
\SNIP{datatype:-BrakeCaliper-1}{%
\ \ {\isacharparenleft}{\kern0pt}brakecaliper\isactrlsub o\isactrlsub i\isactrlsub d{\isacharcolon}{\kern0pt}\ {\isachardoublequoteopen}oid{\isachardoublequoteclose}{\isacharparenright}{\kern0pt}\isanewline}%
\SNIP{datatype:-BrakeCaliper-2}{%
\ \ {\isacharparenleft}{\kern0pt}brakecaliper\isactrlsub s\isactrlsub p\isactrlsub e\isactrlsub c\isactrlsub i\isactrlsub f\isactrlsub i\isactrlsub c\isactrlsub a\isactrlsub t\isactrlsub i\isactrlsub o\isactrlsub n\isactrlsub T\isactrlsub y\isactrlsub p\isactrlsub e{\isacharcolon}{\kern0pt}\ {\isachardoublequoteopen}string\ option{\isachardoublequoteclose}{\isacharparenright}{\kern0pt}\isanewline}%
\SNIP{datatype:-BrakeCaliper-3}{%
\ \ {\isacharparenleft}{\kern0pt}brakecaliper\isactrlsub O\isactrlsub E\isactrlsub M\isactrlsub {\isacharunderscore}{\kern0pt}\isactrlsub n\isactrlsub u\isactrlsub m\isactrlsub b\isactrlsub e\isactrlsub r{\isacharcolon}{\kern0pt}\ {\isachardoublequoteopen}int\ option{\isachardoublequoteclose}{\isacharparenright}{\kern0pt}\isanewline}%
\SNIP{datatype:-BrakeCaliper-4}{%
\ \ {\isacharparenleft}{\kern0pt}brakecaliper\isactrlsub f\isactrlsub i\isactrlsub t\isactrlsub t\isactrlsub i\isactrlsub n\isactrlsub g\isactrlsub P\isactrlsub o\isactrlsub s\isactrlsub i\isactrlsub t\isactrlsub i\isactrlsub o\isactrlsub n{\isacharcolon}{\kern0pt}\ {\isachardoublequoteopen}string\ option{\isachardoublequoteclose}{\isacharparenright}{\kern0pt}\isanewline}%
\SNIP{datatype:-BrakeCaliper-5}{%
\ \ {\isacharparenleft}{\kern0pt}brakecaliper\isactrlsub i\isactrlsub d{\isacharcolon}{\kern0pt}\ {\isachardoublequoteopen}string\ option{\isachardoublequoteclose}{\isacharparenright}{\kern0pt}\isanewline}%
\SNIP{datatype:-BrakeCaliper-6}{%
\ \ {\isacharparenleft}{\kern0pt}brakecaliper\isactrlsub p\isactrlsub i\isactrlsub s\isactrlsub t\isactrlsub o\isactrlsub n\isactrlsub D\isactrlsub i\isactrlsub a\isactrlsub m\isactrlsub e\isactrlsub t\isactrlsub e\isactrlsub r\isactrlsub I\isactrlsub n\isactrlsub M\isactrlsub M{\isacharcolon}{\kern0pt}\ {\isachardoublequoteopen}int\ option{\isachardoublequoteclose}{\isacharparenright}{\kern0pt}\isanewline}%
\SNIP{datatype:-BrakeCaliper-7}{%
\ \ {\isacharparenleft}{\kern0pt}brakecaliper\isactrlsub b\isactrlsub r\isactrlsub a\isactrlsub k\isactrlsub e\isactrlsub D\isactrlsub i\isactrlsub s\isactrlsub k\isactrlsub T\isactrlsub h\isactrlsub i\isactrlsub c\isactrlsub k\isactrlsub n\isactrlsub e\isactrlsub s\isactrlsub s\isactrlsub I\isactrlsub n\isactrlsub M\isactrlsub M{\isacharcolon}{\kern0pt}\ {\isachardoublequoteopen}int\ option{\isachardoublequoteclose}{\isacharparenright}{\kern0pt}}%
\SNIP{datatype:-Parameter-0}{%
\setisabellecontext{Brake{\isacharunderscore}{\kern0pt}System}%
\isakeywordONE{datatype}\isamarkupfalse%
\ {\isasymT}\isactrlsub P\isactrlsub a\isactrlsub r\isactrlsub a\isactrlsub m\isactrlsub e\isactrlsub t\isactrlsub e\isactrlsub r\ {\isacharequal}{\kern0pt}\ mk\isactrlsub P\isactrlsub a\isactrlsub r\isactrlsub a\isactrlsub m\isactrlsub e\isactrlsub t\isactrlsub e\isactrlsub r\ {\isacharparenleft}{\kern0pt}parameter\isactrlsub o\isactrlsub i\isactrlsub d{\isacharcolon}{\kern0pt}\ oid{\isacharparenright}{\kern0pt}\isanewline}%
\SNIP{datatype:-Parameter-1}{%
\ \ {\isacharparenleft}{\kern0pt}parameter\isactrlsub i\isactrlsub d{\isacharcolon}{\kern0pt}\ {\isachardoublequoteopen}string\ option{\isachardoublequoteclose}{\isacharparenright}{\kern0pt}\isanewline}%
\SNIP{datatype:-Parameter-2}{%
\ \ {\isacharparenleft}{\kern0pt}parameter\isactrlsub n\isactrlsub a\isactrlsub m\isactrlsub e{\isacharcolon}{\kern0pt}\ {\isachardoublequoteopen}string\ option{\isachardoublequoteclose}{\isacharparenright}{\kern0pt}\isanewline}%
\SNIP{datatype:-Parameter-3}{%
\ \ {\isacharparenleft}{\kern0pt}parameter\isactrlsub d\isactrlsub e\isactrlsub s\isactrlsub c\isactrlsub r\isactrlsub i\isactrlsub p\isactrlsub t\isactrlsub i\isactrlsub o\isactrlsub n{\isacharcolon}{\kern0pt}\ {\isachardoublequoteopen}string\ option{\isachardoublequoteclose}{\isacharparenright}{\kern0pt}}%
\SNIP{datatype:-Namespace-0}{%
\setisabellecontext{Brake{\isacharunderscore}{\kern0pt}System}%
\isakeywordONE{datatype}\isamarkupfalse%
\ {\isasymT}\isactrlsub N\isactrlsub a\isactrlsub m\isactrlsub e\isactrlsub s\isactrlsub p\isactrlsub a\isactrlsub c\isactrlsub e\ {\isacharequal}{\kern0pt}\ mk\isactrlsub N\isactrlsub a\isactrlsub m\isactrlsub e\isactrlsub s\isactrlsub p\isactrlsub a\isactrlsub c\isactrlsub e\ {\isacharparenleft}{\kern0pt}namespace\isactrlsub o\isactrlsub i\isactrlsub d{\isacharcolon}{\kern0pt}\ oid{\isacharparenright}{\kern0pt}\isanewline}%
\SNIP{datatype:-Namespace-1}{%
\ \ {\isacharparenleft}{\kern0pt}namespace\isactrlsub i\isactrlsub d{\isacharcolon}{\kern0pt}\ {\isachardoublequoteopen}string\ option{\isachardoublequoteclose}{\isacharparenright}{\kern0pt}\isanewline}%
\SNIP{datatype:-Namespace-2}{%
\ \ {\isacharparenleft}{\kern0pt}namespace\isactrlsub n\isactrlsub a\isactrlsub m\isactrlsub e{\isacharcolon}{\kern0pt}\ {\isachardoublequoteopen}string\ option{\isachardoublequoteclose}{\isacharparenright}{\kern0pt}\isanewline}%
\SNIP{datatype:-Namespace-3}{%
\ \ {\isacharparenleft}{\kern0pt}namespace\isactrlsub d\isactrlsub e\isactrlsub s\isactrlsub c\isactrlsub r\isactrlsub i\isactrlsub p\isactrlsub t\isactrlsub i\isactrlsub o\isactrlsub n{\isacharcolon}{\kern0pt}\ {\isachardoublequoteopen}string\ option{\isachardoublequoteclose}{\isacharparenright}{\kern0pt}}%
\SNIP{datatype:-NumericParameter-0}{%
\setisabellecontext{Brake{\isacharunderscore}{\kern0pt}System}%
\isakeywordONE{datatype}\isamarkupfalse%
\ {\isasymT}\isactrlsub N\isactrlsub u\isactrlsub m\isactrlsub e\isactrlsub r\isactrlsub i\isactrlsub c\isactrlsub P\isactrlsub a\isactrlsub r\isactrlsub a\isactrlsub m\isactrlsub e\isactrlsub t\isactrlsub e\isactrlsub r\ {\isacharequal}{\kern0pt}\ mk\isactrlsub N\isactrlsub u\isactrlsub m\isactrlsub e\isactrlsub r\isactrlsub i\isactrlsub c\isactrlsub P\isactrlsub a\isactrlsub r\isactrlsub a\isactrlsub m\isactrlsub e\isactrlsub t\isactrlsub e\isactrlsub r\ %
\isamarkupcmt{Subclass of Parameter%
}\isanewline}%
\SNIP{datatype:-NumericParameter-1}{%
\ \ {\isacharparenleft}{\kern0pt}numericparameter\isactrlsub o\isactrlsub i\isactrlsub d{\isacharcolon}{\kern0pt}\ oid{\isacharparenright}{\kern0pt}\isanewline}%
\SNIP{datatype:-NumericParameter-2}{%
\ \ {\isacharparenleft}{\kern0pt}numericparameter\isactrlsub i\isactrlsub d{\isacharcolon}{\kern0pt}\ {\isachardoublequoteopen}string\ option{\isachardoublequoteclose}{\isacharparenright}{\kern0pt}\isanewline}%
\SNIP{datatype:-NumericParameter-3}{%
\ \ {\isacharparenleft}{\kern0pt}numericparameter\isactrlsub n\isactrlsub a\isactrlsub m\isactrlsub e{\isacharcolon}{\kern0pt}\ {\isachardoublequoteopen}string\ option{\isachardoublequoteclose}{\isacharparenright}{\kern0pt}\isanewline}%
\SNIP{datatype:-NumericParameter-4}{%
\ \ {\isacharparenleft}{\kern0pt}numericparameter\isactrlsub d\isactrlsub e\isactrlsub s\isactrlsub c\isactrlsub r\isactrlsub i\isactrlsub p\isactrlsub t\isactrlsub i\isactrlsub o\isactrlsub n{\isacharcolon}{\kern0pt}\ {\isachardoublequoteopen}string\ option{\isachardoublequoteclose}{\isacharparenright}{\kern0pt}\isanewline}%
\SNIP{datatype:-NumericParameter-5}{%
\ \ {\isacharparenleft}{\kern0pt}numericparameter\isactrlsub v\isactrlsub a\isactrlsub l\isactrlsub u\isactrlsub e{\isacharcolon}{\kern0pt}\ {\isachardoublequoteopen}real\ option{\isachardoublequoteclose}{\isacharparenright}{\kern0pt}\ %
\isamarkupcmt{Actually float, but we use real%
}\isanewline}%
\SNIP{datatype:-NumericParameter-6}{%
\ \ {\isacharparenleft}{\kern0pt}numericparameter\isactrlsub u\isactrlsub n\isactrlsub i\isactrlsub t{\isacharcolon}{\kern0pt}\ {\isachardoublequoteopen}string\ option{\isachardoublequoteclose}{\isacharparenright}{\kern0pt}\ %
\isamarkupcmt{Actually enum, but we use string%
}}%
\SNIP{datatype:-StringParameter-0}{%
\setisabellecontext{Brake{\isacharunderscore}{\kern0pt}System}%
\isakeywordONE{datatype}\isamarkupfalse%
\ {\isasymT}\isactrlsub S\isactrlsub t\isactrlsub r\isactrlsub i\isactrlsub n\isactrlsub g\isactrlsub P\isactrlsub a\isactrlsub r\isactrlsub a\isactrlsub m\isactrlsub e\isactrlsub t\isactrlsub e\isactrlsub r\ {\isacharequal}{\kern0pt}\ mk\isactrlsub S\isactrlsub t\isactrlsub r\isactrlsub i\isactrlsub n\isactrlsub g\isactrlsub P\isactrlsub a\isactrlsub r\isactrlsub a\isactrlsub m\isactrlsub e\isactrlsub t\isactrlsub e\isactrlsub r\ %
\isamarkupcmt{Subclass of Parameter%
}\isanewline}%
\SNIP{datatype:-StringParameter-1}{%
\ \ {\isacharparenleft}{\kern0pt}stringparameter\isactrlsub o\isactrlsub i\isactrlsub d{\isacharcolon}{\kern0pt}\ oid{\isacharparenright}{\kern0pt}\isanewline}%
\SNIP{datatype:-StringParameter-2}{%
\ \ {\isacharparenleft}{\kern0pt}stringparameter\isactrlsub i\isactrlsub d{\isacharcolon}{\kern0pt}\ {\isachardoublequoteopen}string\ option{\isachardoublequoteclose}{\isacharparenright}{\kern0pt}\isanewline}%
\SNIP{datatype:-StringParameter-3}{%
\ \ {\isacharparenleft}{\kern0pt}stringparameter\isactrlsub n\isactrlsub a\isactrlsub m\isactrlsub e{\isacharcolon}{\kern0pt}\ {\isachardoublequoteopen}string\ option{\isachardoublequoteclose}{\isacharparenright}{\kern0pt}\isanewline}%
\SNIP{datatype:-StringParameter-4}{%
\ \ {\isacharparenleft}{\kern0pt}stringparameter\isactrlsub d\isactrlsub e\isactrlsub s\isactrlsub c\isactrlsub r\isactrlsub i\isactrlsub p\isactrlsub t\isactrlsub i\isactrlsub o\isactrlsub n{\isacharcolon}{\kern0pt}\ {\isachardoublequoteopen}string\ option{\isachardoublequoteclose}{\isacharparenright}{\kern0pt}\isanewline}%
\SNIP{datatype:-StringParameter-5}{%
\ \ {\isacharparenleft}{\kern0pt}stringparameter\isactrlsub v\isactrlsub a\isactrlsub l\isactrlsub u\isactrlsub e{\isacharcolon}{\kern0pt}\ {\isachardoublequoteopen}string\ option{\isachardoublequoteclose}{\isacharparenright}{\kern0pt}\isanewline}%
\SNIP{datatype:-StringParameter-6}{%
\ \ {\isacharparenleft}{\kern0pt}stringparameter\isactrlsub u\isactrlsub n\isactrlsub i\isactrlsub t{\isacharcolon}{\kern0pt}\ {\isachardoublequoteopen}string\ option{\isachardoublequoteclose}{\isacharparenright}{\kern0pt}\ %
\isamarkupcmt{Actually enum class, but we just use string%
}}%
\SNIP{datatype:-BooleanParameter-0}{%
\setisabellecontext{Brake{\isacharunderscore}{\kern0pt}System}%
\isakeywordONE{datatype}\isamarkupfalse%
\ {\isasymT}\isactrlsub B\isactrlsub o\isactrlsub o\isactrlsub l\isactrlsub e\isactrlsub a\isactrlsub n\isactrlsub P\isactrlsub a\isactrlsub r\isactrlsub a\isactrlsub m\isactrlsub e\isactrlsub t\isactrlsub e\isactrlsub r\ {\isacharequal}{\kern0pt}\ mk\isactrlsub B\isactrlsub o\isactrlsub o\isactrlsub l\isactrlsub e\isactrlsub a\isactrlsub n\isactrlsub P\isactrlsub a\isactrlsub r\isactrlsub a\isactrlsub m\isactrlsub e\isactrlsub t\isactrlsub e\isactrlsub r\ %
\isamarkupcmt{Subclass of Parameter%
}\isanewline}%
\SNIP{datatype:-BooleanParameter-1}{%
\ \ {\isacharparenleft}{\kern0pt}booleanparameter\isactrlsub o\isactrlsub i\isactrlsub d{\isacharcolon}{\kern0pt}\ oid{\isacharparenright}{\kern0pt}\isanewline}%
\SNIP{datatype:-BooleanParameter-2}{%
\ \ {\isacharparenleft}{\kern0pt}booleanparameter\isactrlsub i\isactrlsub d{\isacharcolon}{\kern0pt}\ {\isachardoublequoteopen}string\ option{\isachardoublequoteclose}{\isacharparenright}{\kern0pt}\isanewline}%
\SNIP{datatype:-BooleanParameter-3}{%
\ \ {\isacharparenleft}{\kern0pt}booleanparameter\isactrlsub n\isactrlsub a\isactrlsub m\isactrlsub e{\isacharcolon}{\kern0pt}\ {\isachardoublequoteopen}string\ option{\isachardoublequoteclose}{\isacharparenright}{\kern0pt}\isanewline}%
\SNIP{datatype:-BooleanParameter-4}{%
\ \ {\isacharparenleft}{\kern0pt}booleanparameter\isactrlsub d\isactrlsub e\isactrlsub s\isactrlsub c\isactrlsub r\isactrlsub i\isactrlsub p\isactrlsub t\isactrlsub i\isactrlsub o\isactrlsub n{\isacharcolon}{\kern0pt}\ {\isachardoublequoteopen}string\ option{\isachardoublequoteclose}{\isacharparenright}{\kern0pt}\isanewline}%
\SNIP{datatype:-BooleanParameter-5}{%
\ \ {\isacharparenleft}{\kern0pt}booleanparameter\isactrlsub v\isactrlsub a\isactrlsub l\isactrlsub u\isactrlsub e{\isacharcolon}{\kern0pt}\ {\isachardoublequoteopen}bool\ option{\isachardoublequoteclose}{\isacharparenright}{\kern0pt}}%
\SNIP{datatype:-CAD-Model-0}{%
\setisabellecontext{Brake{\isacharunderscore}{\kern0pt}System}%
\isakeywordONE{datatype}\isamarkupfalse%
\ {\isasymT}\isactrlsub C\isactrlsub A\isactrlsub D\isactrlsub {\isacharunderscore}{\kern0pt}\isactrlsub M\isactrlsub o\isactrlsub d\isactrlsub e\isactrlsub l\ {\isacharequal}{\kern0pt}\ mk\isactrlsub C\isactrlsub A\isactrlsub D\isactrlsub {\isacharunderscore}{\kern0pt}\isactrlsub M\isactrlsub o\isactrlsub d\isactrlsub e\isactrlsub l\ {\isacharparenleft}{\kern0pt}cad{\isacharunderscore}{\kern0pt}model\isactrlsub o\isactrlsub i\isactrlsub d{\isacharcolon}{\kern0pt}\ oid{\isacharparenright}{\kern0pt}\isanewline}%
\SNIP{datatype:-CAD-Model-1}{%
\ \ {\isacharparenleft}{\kern0pt}cad{\isacharunderscore}{\kern0pt}model\isactrlsub i\isactrlsub d{\isacharcolon}{\kern0pt}\ {\isachardoublequoteopen}string\ option{\isachardoublequoteclose}{\isacharparenright}{\kern0pt}\isanewline}%
\SNIP{datatype:-CAD-Model-2}{%
\ \ {\isacharparenleft}{\kern0pt}cad{\isacharunderscore}{\kern0pt}model\isactrlsub n\isactrlsub a\isactrlsub m\isactrlsub e{\isacharcolon}{\kern0pt}\ {\isachardoublequoteopen}string\ option{\isachardoublequoteclose}{\isacharparenright}{\kern0pt}}%
\SNIP{datatype:-BrakeSystem-0}{%
\setisabellecontext{Brake{\isacharunderscore}{\kern0pt}System}%
\isakeywordONE{datatype}\isamarkupfalse%
\ {\isasymT}\isactrlsub B\isactrlsub r\isactrlsub a\isactrlsub k\isactrlsub e\isactrlsub S\isactrlsub y\isactrlsub s\isactrlsub t\isactrlsub e\isactrlsub m\ {\isacharequal}{\kern0pt}\ mk\isactrlsub B\isactrlsub r\isactrlsub a\isactrlsub k\isactrlsub e\isactrlsub S\isactrlsub y\isactrlsub s\isactrlsub t\isactrlsub e\isactrlsub m\ {\isacharparenleft}{\kern0pt}brakesystem\isactrlsub o\isactrlsub i\isactrlsub d{\isacharcolon}{\kern0pt}\ oid{\isacharparenright}{\kern0pt}\isanewline}%
\SNIP{datatype:-BrakeSystem-1}{%
\ \ {\isacharparenleft}{\kern0pt}brakesystem\isactrlsub s\isactrlsub p\isactrlsub e\isactrlsub c\isactrlsub i\isactrlsub f\isactrlsub i\isactrlsub c\isactrlsub a\isactrlsub t\isactrlsub i\isactrlsub o\isactrlsub n\isactrlsub T\isactrlsub y\isactrlsub p\isactrlsub e{\isacharcolon}{\kern0pt}\ {\isachardoublequoteopen}string\ option{\isachardoublequoteclose}{\isacharparenright}{\kern0pt}\isanewline}%
\SNIP{datatype:-BrakeSystem-2}{%
\ \ {\isacharparenleft}{\kern0pt}brakesystem\isactrlsub i\isactrlsub n\isactrlsub s\isactrlsub t\isactrlsub a\isactrlsub n\isactrlsub c\isactrlsub e\isactrlsub N\isactrlsub a\isactrlsub m\isactrlsub e{\isacharcolon}{\kern0pt}\ {\isachardoublequoteopen}string\ option{\isachardoublequoteclose}{\isacharparenright}{\kern0pt}}%
\SNIP{datatype:--0}{%
\setisabellecontext{Brake{\isacharunderscore}{\kern0pt}System}%
\isakeywordONE{datatype}\isamarkupfalse%
\ {\isasymAA}\ {\isacharequal}{\kern0pt}\ in\isactrlsub B\isactrlsub r\isactrlsub a\isactrlsub k\isactrlsub e\isactrlsub S\isactrlsub y\isactrlsub s\isactrlsub t\isactrlsub e\isactrlsub m\ {\isasymT}\isactrlsub B\isactrlsub r\isactrlsub a\isactrlsub k\isactrlsub e\isactrlsub S\isactrlsub y\isactrlsub s\isactrlsub t\isactrlsub e\isactrlsub m\ {\isacharbar}{\kern0pt}\isanewline}%
\SNIP{datatype:--1}{%
\ \ \ \ \ \ \ \ in\isactrlsub B\isactrlsub r\isactrlsub a\isactrlsub k\isactrlsub e\isactrlsub C\isactrlsub o\isactrlsub m\isactrlsub p\isactrlsub o\isactrlsub n\isactrlsub e\isactrlsub n\isactrlsub t\ {\isasymT}\isactrlsub B\isactrlsub r\isactrlsub a\isactrlsub k\isactrlsub e\isactrlsub C\isactrlsub o\isactrlsub m\isactrlsub p\isactrlsub o\isactrlsub n\isactrlsub e\isactrlsub n\isactrlsub t\ {\isacharbar}{\kern0pt}\isanewline}%
\SNIP{datatype:--2}{%
\ \ \ \ \ \ \ \ in\isactrlsub A\isactrlsub B\isactrlsub S\isactrlsub S\isactrlsub e\isactrlsub n\isactrlsub s\isactrlsub o\isactrlsub r\ {\isasymT}\isactrlsub A\isactrlsub B\isactrlsub S\isactrlsub S\isactrlsub e\isactrlsub n\isactrlsub s\isactrlsub o\isactrlsub r\ {\isacharbar}{\kern0pt}\ in\isactrlsub B\isactrlsub r\isactrlsub a\isactrlsub k\isactrlsub e\isactrlsub C\isactrlsub a\isactrlsub l\isactrlsub i\isactrlsub p\isactrlsub e\isactrlsub r\ {\isasymT}\isactrlsub B\isactrlsub r\isactrlsub a\isactrlsub k\isactrlsub e\isactrlsub C\isactrlsub a\isactrlsub l\isactrlsub i\isactrlsub p\isactrlsub e\isactrlsub r\ {\isacharbar}{\kern0pt}\isanewline}%
\SNIP{datatype:--3}{%
\ \ \ \ \ \ \ \ in\isactrlsub B\isactrlsub r\isactrlsub a\isactrlsub k\isactrlsub e\isactrlsub H\isactrlsub o\isactrlsub s\isactrlsub e\ {\isasymT}\isactrlsub B\isactrlsub r\isactrlsub a\isactrlsub k\isactrlsub e\isactrlsub H\isactrlsub o\isactrlsub s\isactrlsub e\ {\isacharbar}{\kern0pt}\ in\isactrlsub B\isactrlsub r\isactrlsub a\isactrlsub k\isactrlsub e\isactrlsub D\isactrlsub i\isactrlsub s\isactrlsub k\ {\isasymT}\isactrlsub B\isactrlsub r\isactrlsub a\isactrlsub k\isactrlsub e\isactrlsub D\isactrlsub i\isactrlsub s\isactrlsub k\ {\isacharbar}{\kern0pt}\isanewline}%
\SNIP{datatype:--4}{%
\ \ \ \ \ \ \ \ in\isactrlsub B\isactrlsub r\isactrlsub a\isactrlsub k\isactrlsub e\isactrlsub P\isactrlsub a\isactrlsub d\ {\isasymT}\isactrlsub B\isactrlsub r\isactrlsub a\isactrlsub k\isactrlsub e\isactrlsub P\isactrlsub a\isactrlsub d\ {\isacharbar}{\kern0pt}\ in\isactrlsub C\isactrlsub A\isactrlsub D\isactrlsub {\isacharunderscore}{\kern0pt}\isactrlsub M\isactrlsub o\isactrlsub d\isactrlsub e\isactrlsub l\ {\isasymT}\isactrlsub C\isactrlsub A\isactrlsub D\isactrlsub {\isacharunderscore}{\kern0pt}\isactrlsub M\isactrlsub o\isactrlsub d\isactrlsub e\isactrlsub l\ {\isacharbar}{\kern0pt}\isanewline}%
\SNIP{datatype:--5}{%
\ \ \ \ \ \ \ \ in\isactrlsub N\isactrlsub a\isactrlsub m\isactrlsub e\isactrlsub s\isactrlsub p\isactrlsub a\isactrlsub c\isactrlsub e\ {\isasymT}\isactrlsub N\isactrlsub a\isactrlsub m\isactrlsub e\isactrlsub s\isactrlsub p\isactrlsub a\isactrlsub c\isactrlsub e\ {\isacharbar}{\kern0pt}\ in\isactrlsub P\isactrlsub a\isactrlsub r\isactrlsub a\isactrlsub m\isactrlsub e\isactrlsub t\isactrlsub e\isactrlsub r\ {\isasymT}\isactrlsub P\isactrlsub a\isactrlsub r\isactrlsub a\isactrlsub m\isactrlsub e\isactrlsub t\isactrlsub e\isactrlsub r\ {\isacharbar}{\kern0pt}\isanewline}%
\SNIP{datatype:--6}{%
\ \ \ \ \ \ \ \ in\isactrlsub N\isactrlsub u\isactrlsub m\isactrlsub e\isactrlsub r\isactrlsub i\isactrlsub c\isactrlsub P\isactrlsub a\isactrlsub r\isactrlsub a\isactrlsub m\isactrlsub e\isactrlsub t\isactrlsub e\isactrlsub r\ {\isasymT}\isactrlsub N\isactrlsub u\isactrlsub m\isactrlsub e\isactrlsub r\isactrlsub i\isactrlsub c\isactrlsub P\isactrlsub a\isactrlsub r\isactrlsub a\isactrlsub m\isactrlsub e\isactrlsub t\isactrlsub e\isactrlsub r\ {\isacharbar}{\kern0pt}\isanewline}%
\SNIP{datatype:--7}{%
\ \ \ \ \ \ \ \ in\isactrlsub S\isactrlsub t\isactrlsub r\isactrlsub i\isactrlsub n\isactrlsub g\isactrlsub P\isactrlsub a\isactrlsub r\isactrlsub a\isactrlsub m\isactrlsub e\isactrlsub t\isactrlsub e\isactrlsub r\ {\isasymT}\isactrlsub S\isactrlsub t\isactrlsub r\isactrlsub i\isactrlsub n\isactrlsub g\isactrlsub P\isactrlsub a\isactrlsub r\isactrlsub a\isactrlsub m\isactrlsub e\isactrlsub t\isactrlsub e\isactrlsub r\ {\isacharbar}{\kern0pt}\isanewline}%
\SNIP{datatype:--8}{%
\ \ \ \ \ \ \ \ in\isactrlsub B\isactrlsub o\isactrlsub o\isactrlsub l\isactrlsub e\isactrlsub a\isactrlsub n\isactrlsub P\isactrlsub a\isactrlsub r\isactrlsub a\isactrlsub m\isactrlsub e\isactrlsub t\isactrlsub e\isactrlsub r\ {\isasymT}\isactrlsub B\isactrlsub o\isactrlsub o\isactrlsub l\isactrlsub e\isactrlsub a\isactrlsub n\isactrlsub P\isactrlsub a\isactrlsub r\isactrlsub a\isactrlsub m\isactrlsub e\isactrlsub t\isactrlsub e\isactrlsub r}%
\SNIP{subsection:d7603e-0}{%
\setisabellecontext{Brake{\isacharunderscore}{\kern0pt}System}%
\isadelimdocument
\endisadelimdocument
\isatagdocument
OCL Type Correspondances\isamarkuptrue%
\endisatagdocument
\isadelimdocument
\endisadelimdocument
}%
\SNIP{type_synonym:Boolean-0}{%
\setisabellecontext{Brake{\isacharunderscore}{\kern0pt}System}%
\isakeywordONE{type{\isacharunderscore}{\kern0pt}synonym}\isamarkupfalse%
\ Boolean\ \ \ \ \ \ \ \ \ \ \ \ \ {\isacharequal}{\kern0pt}\ {\isachardoublequoteopen}{\isasymAA}\ Boolean{\isachardoublequoteclose}}%
\SNIP{type_synonym:Integer-0}{%
\setisabellecontext{Brake{\isacharunderscore}{\kern0pt}System}%
\isakeywordONE{type{\isacharunderscore}{\kern0pt}synonym}\isamarkupfalse%
\ Integer\ \ \ \ \ \ \ \ \ \ \ \ \ \ \ {\isacharequal}{\kern0pt}\ {\isachardoublequoteopen}{\isasymAA}\ Integer{\isachardoublequoteclose}}%
\SNIP{type_synonym:String-0}{%
\setisabellecontext{Brake{\isacharunderscore}{\kern0pt}System}%
\isakeywordONE{type{\isacharunderscore}{\kern0pt}synonym}\isamarkupfalse%
\ String\ \ \ \ \ \ \ \ \ \ \ \ \ \ \ \ {\isacharequal}{\kern0pt}\ {\isachardoublequoteopen}{\isasymAA}\ String{\isachardoublequoteclose}}%
\SNIP{type_synonym:Real-0}{%
\setisabellecontext{Brake{\isacharunderscore}{\kern0pt}System}%
\isakeywordONE{type{\isacharunderscore}{\kern0pt}synonym}\isamarkupfalse%
\ Real\ \ \ \ \ \ \ \ \ \ \ \ \ \ \ \ \ \ {\isacharequal}{\kern0pt}\ {\isachardoublequoteopen}{\isasymAA}\ Real{\isachardoublequoteclose}}%
\SNIP{type_synonym:Void-0}{%
\setisabellecontext{Brake{\isacharunderscore}{\kern0pt}System}%
\isakeywordONE{type{\isacharunderscore}{\kern0pt}synonym}\isamarkupfalse%
\ Void\ \ \ \ \ \ \ \ \ \ \ \ \ \ \ \ \ \ {\isacharequal}{\kern0pt}\ {\isachardoublequoteopen}{\isasymAA}\ Void{\isachardoublequoteclose}}%
\SNIP{type_synonym:BrakeSystem-0}{%
\setisabellecontext{Brake{\isacharunderscore}{\kern0pt}System}%
\isakeywordONE{type{\isacharunderscore}{\kern0pt}synonym}\isamarkupfalse%
\ BrakeSystem\ \ \ \ \ \ \ \ \ \ {\isacharequal}{\kern0pt}\ {\isachardoublequoteopen}{\isacharparenleft}{\kern0pt}{\isasymAA}{\isacharcomma}{\kern0pt}\ {\isasymT}\isactrlsub B\isactrlsub r\isactrlsub a\isactrlsub k\isactrlsub e\isactrlsub S\isactrlsub y\isactrlsub s\isactrlsub t\isactrlsub e\isactrlsub m\ option\ option{\isacharparenright}{\kern0pt}\ val{\isachardoublequoteclose}}%
\SNIP{type_synonym:BrakeComponent-0}{%
\setisabellecontext{Brake{\isacharunderscore}{\kern0pt}System}%
\isakeywordONE{type{\isacharunderscore}{\kern0pt}synonym}\isamarkupfalse%
\ BrakeComponent\ {\isacharequal}{\kern0pt}\ {\isachardoublequoteopen}{\isacharparenleft}{\kern0pt}{\isasymAA}{\isacharcomma}{\kern0pt}\ {\isasymT}\isactrlsub B\isactrlsub r\isactrlsub a\isactrlsub k\isactrlsub e\isactrlsub C\isactrlsub o\isactrlsub m\isactrlsub p\isactrlsub o\isactrlsub n\isactrlsub e\isactrlsub n\isactrlsub t\ option\ option{\isacharparenright}{\kern0pt}\ val{\isachardoublequoteclose}}%
\SNIP{type_synonym:ABSSensor-0}{%
\setisabellecontext{Brake{\isacharunderscore}{\kern0pt}System}%
\isakeywordONE{type{\isacharunderscore}{\kern0pt}synonym}\isamarkupfalse%
\ ABSSensor\ \ \ \ \ \ \ \ \ \ \ \ {\isacharequal}{\kern0pt}\ {\isachardoublequoteopen}{\isacharparenleft}{\kern0pt}{\isasymAA}{\isacharcomma}{\kern0pt}\ {\isasymT}\isactrlsub A\isactrlsub B\isactrlsub S\isactrlsub S\isactrlsub e\isactrlsub n\isactrlsub s\isactrlsub o\isactrlsub r\ option\ option{\isacharparenright}{\kern0pt}\ val{\isachardoublequoteclose}}%
\SNIP{type_synonym:BrakeCaliper-0}{%
\setisabellecontext{Brake{\isacharunderscore}{\kern0pt}System}%
\isakeywordONE{type{\isacharunderscore}{\kern0pt}synonym}\isamarkupfalse%
\ BrakeCaliper\ \ \ \ \ \ \ \ \ {\isacharequal}{\kern0pt}\ {\isachardoublequoteopen}{\isacharparenleft}{\kern0pt}{\isasymAA}{\isacharcomma}{\kern0pt}\ {\isasymT}\isactrlsub B\isactrlsub r\isactrlsub a\isactrlsub k\isactrlsub e\isactrlsub C\isactrlsub a\isactrlsub l\isactrlsub i\isactrlsub p\isactrlsub e\isactrlsub r\ option\ option{\isacharparenright}{\kern0pt}\ val{\isachardoublequoteclose}}%
\SNIP{type_synonym:BrakeHose-0}{%
\setisabellecontext{Brake{\isacharunderscore}{\kern0pt}System}%
\isakeywordONE{type{\isacharunderscore}{\kern0pt}synonym}\isamarkupfalse%
\ BrakeHose\ \ \ \ \ \ \ \ \ \ \ \ {\isacharequal}{\kern0pt}\ {\isachardoublequoteopen}{\isacharparenleft}{\kern0pt}{\isasymAA}{\isacharcomma}{\kern0pt}\ {\isasymT}\isactrlsub B\isactrlsub r\isactrlsub a\isactrlsub k\isactrlsub e\isactrlsub H\isactrlsub o\isactrlsub s\isactrlsub e\ option\ option{\isacharparenright}{\kern0pt}\ val{\isachardoublequoteclose}}%
\SNIP{type_synonym:BrakeDisk-0}{%
\setisabellecontext{Brake{\isacharunderscore}{\kern0pt}System}%
\isakeywordONE{type{\isacharunderscore}{\kern0pt}synonym}\isamarkupfalse%
\ BrakeDisk\ \ \ \ \ \ \ \ \ \ \ \ {\isacharequal}{\kern0pt}\ {\isachardoublequoteopen}{\isacharparenleft}{\kern0pt}{\isasymAA}{\isacharcomma}{\kern0pt}\ {\isasymT}\isactrlsub B\isactrlsub r\isactrlsub a\isactrlsub k\isactrlsub e\isactrlsub D\isactrlsub i\isactrlsub s\isactrlsub k\ option\ option{\isacharparenright}{\kern0pt}\ val{\isachardoublequoteclose}}%
\SNIP{type_synonym:BrakePad-0}{%
\setisabellecontext{Brake{\isacharunderscore}{\kern0pt}System}%
\isakeywordONE{type{\isacharunderscore}{\kern0pt}synonym}\isamarkupfalse%
\ BrakePad\ \ \ \ \ \ \ \ \ \ \ \ \ {\isacharequal}{\kern0pt}\ {\isachardoublequoteopen}{\isacharparenleft}{\kern0pt}{\isasymAA}{\isacharcomma}{\kern0pt}\ {\isasymT}\isactrlsub B\isactrlsub r\isactrlsub a\isactrlsub k\isactrlsub e\isactrlsub P\isactrlsub a\isactrlsub d\ option\ option{\isacharparenright}{\kern0pt}\ val{\isachardoublequoteclose}}%
\SNIP{type_synonym:CAD-Model-0}{%
\setisabellecontext{Brake{\isacharunderscore}{\kern0pt}System}%
\isakeywordONE{type{\isacharunderscore}{\kern0pt}synonym}\isamarkupfalse%
\ CAD{\isacharunderscore}{\kern0pt}Model\ \ \ \ \ \ \ \ \ \ {\isacharequal}{\kern0pt}\ {\isachardoublequoteopen}{\isacharparenleft}{\kern0pt}{\isasymAA}{\isacharcomma}{\kern0pt}\ {\isasymT}\isactrlsub C\isactrlsub A\isactrlsub D\isactrlsub {\isacharunderscore}{\kern0pt}\isactrlsub M\isactrlsub o\isactrlsub d\isactrlsub e\isactrlsub l\ option\ option{\isacharparenright}{\kern0pt}\ val{\isachardoublequoteclose}}%
\SNIP{type_synonym:Namespace-0}{%
\setisabellecontext{Brake{\isacharunderscore}{\kern0pt}System}%
\isakeywordONE{type{\isacharunderscore}{\kern0pt}synonym}\isamarkupfalse%
\ Namespace\ \ \ \ \ \ \ \ \ \ \ \ {\isacharequal}{\kern0pt}\ {\isachardoublequoteopen}{\isacharparenleft}{\kern0pt}{\isasymAA}{\isacharcomma}{\kern0pt}\ {\isasymT}\isactrlsub N\isactrlsub a\isactrlsub m\isactrlsub e\isactrlsub s\isactrlsub p\isactrlsub a\isactrlsub c\isactrlsub e\ option\ option{\isacharparenright}{\kern0pt}\ val{\isachardoublequoteclose}}%
\SNIP{type_synonym:Parameter-0}{%
\setisabellecontext{Brake{\isacharunderscore}{\kern0pt}System}%
\isakeywordONE{type{\isacharunderscore}{\kern0pt}synonym}\isamarkupfalse%
\ Parameter\ \ \ \ \ \ \ \ \ \ \ \ {\isacharequal}{\kern0pt}\ {\isachardoublequoteopen}{\isacharparenleft}{\kern0pt}{\isasymAA}{\isacharcomma}{\kern0pt}\ {\isasymT}\isactrlsub P\isactrlsub a\isactrlsub r\isactrlsub a\isactrlsub m\isactrlsub e\isactrlsub t\isactrlsub e\isactrlsub r\ option\ option{\isacharparenright}{\kern0pt}\ val{\isachardoublequoteclose}}%
\SNIP{type_synonym:NumericParameter-0}{%
\setisabellecontext{Brake{\isacharunderscore}{\kern0pt}System}%
\isakeywordONE{type{\isacharunderscore}{\kern0pt}synonym}\isamarkupfalse%
\ NumericParameter\ {\isacharequal}{\kern0pt}\ {\isachardoublequoteopen}{\isacharparenleft}{\kern0pt}{\isasymAA}{\isacharcomma}{\kern0pt}\ {\isasymT}\isactrlsub N\isactrlsub u\isactrlsub m\isactrlsub e\isactrlsub r\isactrlsub i\isactrlsub c\isactrlsub P\isactrlsub a\isactrlsub r\isactrlsub a\isactrlsub m\isactrlsub e\isactrlsub t\isactrlsub e\isactrlsub r\ option\ option{\isacharparenright}{\kern0pt}\ val{\isachardoublequoteclose}}%
\SNIP{type_synonym:StringParameter-0}{%
\setisabellecontext{Brake{\isacharunderscore}{\kern0pt}System}%
\isakeywordONE{type{\isacharunderscore}{\kern0pt}synonym}\isamarkupfalse%
\ StringParameter\ \ \ \ \ \ {\isacharequal}{\kern0pt}\ {\isachardoublequoteopen}{\isacharparenleft}{\kern0pt}{\isasymAA}{\isacharcomma}{\kern0pt}\ {\isasymT}\isactrlsub S\isactrlsub t\isactrlsub r\isactrlsub i\isactrlsub n\isactrlsub g\isactrlsub P\isactrlsub a\isactrlsub r\isactrlsub a\isactrlsub m\isactrlsub e\isactrlsub t\isactrlsub e\isactrlsub r\ option\ option{\isacharparenright}{\kern0pt}\ val{\isachardoublequoteclose}}%
\SNIP{type_synonym:BooleanParameter-0}{%
\setisabellecontext{Brake{\isacharunderscore}{\kern0pt}System}%
\isakeywordONE{type{\isacharunderscore}{\kern0pt}synonym}\isamarkupfalse%
\ BooleanParameter\ \ \ \ \ {\isacharequal}{\kern0pt}\ {\isachardoublequoteopen}{\isacharparenleft}{\kern0pt}{\isasymAA}{\isacharcomma}{\kern0pt}\ {\isasymT}\isactrlsub B\isactrlsub o\isactrlsub o\isactrlsub l\isactrlsub e\isactrlsub a\isactrlsub n\isactrlsub P\isactrlsub a\isactrlsub r\isactrlsub a\isactrlsub m\isactrlsub e\isactrlsub t\isactrlsub e\isactrlsub r\ option\ option{\isacharparenright}{\kern0pt}\ val{\isachardoublequoteclose}}%
\SNIP{type_synonym:Set-Boolean-0}{%
\setisabellecontext{Brake{\isacharunderscore}{\kern0pt}System}%
\isakeywordONE{type{\isacharunderscore}{\kern0pt}synonym}\isamarkupfalse%
\ Set{\isacharunderscore}{\kern0pt}Boolean\ \ \ \ \ \ \ \ \ \ \ \ \ \ \ {\isacharequal}{\kern0pt}\ {\isachardoublequoteopen}{\isacharparenleft}{\kern0pt}{\isasymAA}{\isacharcomma}{\kern0pt}\ bool\ option\ option{\isacharparenright}{\kern0pt}\ Set{\isachardoublequoteclose}}%
\SNIP{type_synonym:Set-Integer-0}{%
\setisabellecontext{Brake{\isacharunderscore}{\kern0pt}System}%
\isakeywordONE{type{\isacharunderscore}{\kern0pt}synonym}\isamarkupfalse%
\ Set{\isacharunderscore}{\kern0pt}Integer\ \ \ \ \ \ \ \ \ \ \ \ \ \ \ {\isacharequal}{\kern0pt}\ {\isachardoublequoteopen}{\isacharparenleft}{\kern0pt}{\isasymAA}{\isacharcomma}{\kern0pt}\ int\ option\ option{\isacharparenright}{\kern0pt}\ Set{\isachardoublequoteclose}}%
\SNIP{type_synonym:Set-BrakeSystem-0}{%
\setisabellecontext{Brake{\isacharunderscore}{\kern0pt}System}%
\isakeywordONE{type{\isacharunderscore}{\kern0pt}synonym}\isamarkupfalse%
\ Set{\isacharunderscore}{\kern0pt}BrakeSystem\ \ \ \ \ \ \ \ {\isacharequal}{\kern0pt}\ {\isachardoublequoteopen}{\isacharparenleft}{\kern0pt}{\isasymAA}{\isacharcomma}{\kern0pt}\ {\isasymT}\isactrlsub B\isactrlsub r\isactrlsub a\isactrlsub k\isactrlsub e\isactrlsub S\isactrlsub y\isactrlsub s\isactrlsub t\isactrlsub e\isactrlsub m\ option\ option{\isacharparenright}{\kern0pt}\ Set{\isachardoublequoteclose}}%
\SNIP{type_synonym:Set-BrakeComponent-0}{%
\setisabellecontext{Brake{\isacharunderscore}{\kern0pt}System}%
\isakeywordONE{type{\isacharunderscore}{\kern0pt}synonym}\isamarkupfalse%
\ Set{\isacharunderscore}{\kern0pt}BrakeComponent\ \ \ {\isacharequal}{\kern0pt}\ {\isachardoublequoteopen}{\isacharparenleft}{\kern0pt}{\isasymAA}{\isacharcomma}{\kern0pt}\ {\isasymT}\isactrlsub B\isactrlsub r\isactrlsub a\isactrlsub k\isactrlsub e\isactrlsub C\isactrlsub o\isactrlsub m\isactrlsub p\isactrlsub o\isactrlsub n\isactrlsub e\isactrlsub n\isactrlsub t\ option\ option{\isacharparenright}{\kern0pt}\ Set{\isachardoublequoteclose}}%
\SNIP{type_synonym:Set-ABSSensor-0}{%
\setisabellecontext{Brake{\isacharunderscore}{\kern0pt}System}%
\isakeywordONE{type{\isacharunderscore}{\kern0pt}synonym}\isamarkupfalse%
\ Set{\isacharunderscore}{\kern0pt}ABSSensor\ \ \ \ \ \ \ \ \ \ {\isacharequal}{\kern0pt}\ {\isachardoublequoteopen}{\isacharparenleft}{\kern0pt}{\isasymAA}{\isacharcomma}{\kern0pt}\ {\isasymT}\isactrlsub A\isactrlsub B\isactrlsub S\isactrlsub S\isactrlsub e\isactrlsub n\isactrlsub s\isactrlsub o\isactrlsub r\ option\ option{\isacharparenright}{\kern0pt}\ Set{\isachardoublequoteclose}}%
\SNIP{type_synonym:Set-BrakeCaliper-0}{%
\setisabellecontext{Brake{\isacharunderscore}{\kern0pt}System}%
\isakeywordONE{type{\isacharunderscore}{\kern0pt}synonym}\isamarkupfalse%
\ Set{\isacharunderscore}{\kern0pt}BrakeCaliper\ \ \ \ \ \ \ {\isacharequal}{\kern0pt}\ {\isachardoublequoteopen}{\isacharparenleft}{\kern0pt}{\isasymAA}{\isacharcomma}{\kern0pt}\ {\isasymT}\isactrlsub B\isactrlsub r\isactrlsub a\isactrlsub k\isactrlsub e\isactrlsub C\isactrlsub a\isactrlsub l\isactrlsub i\isactrlsub p\isactrlsub e\isactrlsub r\ option\ option{\isacharparenright}{\kern0pt}\ Set{\isachardoublequoteclose}}%
\SNIP{type_synonym:Set-BrakeHose-0}{%
\setisabellecontext{Brake{\isacharunderscore}{\kern0pt}System}%
\isakeywordONE{type{\isacharunderscore}{\kern0pt}synonym}\isamarkupfalse%
\ Set{\isacharunderscore}{\kern0pt}BrakeHose\ \ \ \ \ \ \ \ \ \ {\isacharequal}{\kern0pt}\ {\isachardoublequoteopen}{\isacharparenleft}{\kern0pt}{\isasymAA}{\isacharcomma}{\kern0pt}\ {\isasymT}\isactrlsub B\isactrlsub r\isactrlsub a\isactrlsub k\isactrlsub e\isactrlsub H\isactrlsub o\isactrlsub s\isactrlsub e\ option\ option{\isacharparenright}{\kern0pt}\ Set{\isachardoublequoteclose}}%
\SNIP{type_synonym:Set-BrakeDisk-0}{%
\setisabellecontext{Brake{\isacharunderscore}{\kern0pt}System}%
\isakeywordONE{type{\isacharunderscore}{\kern0pt}synonym}\isamarkupfalse%
\ Set{\isacharunderscore}{\kern0pt}BrakeDisk\ \ \ \ \ \ \ \ \ \ {\isacharequal}{\kern0pt}\ {\isachardoublequoteopen}{\isacharparenleft}{\kern0pt}{\isasymAA}{\isacharcomma}{\kern0pt}\ {\isasymT}\isactrlsub B\isactrlsub r\isactrlsub a\isactrlsub k\isactrlsub e\isactrlsub D\isactrlsub i\isactrlsub s\isactrlsub k\ option\ option{\isacharparenright}{\kern0pt}\ Set{\isachardoublequoteclose}}%
\SNIP{type_synonym:Set-BrakePad-0}{%
\setisabellecontext{Brake{\isacharunderscore}{\kern0pt}System}%
\isakeywordONE{type{\isacharunderscore}{\kern0pt}synonym}\isamarkupfalse%
\ Set{\isacharunderscore}{\kern0pt}BrakePad\ \ \ \ \ \ \ \ \ \ \ {\isacharequal}{\kern0pt}\ {\isachardoublequoteopen}{\isacharparenleft}{\kern0pt}{\isasymAA}{\isacharcomma}{\kern0pt}\ {\isasymT}\isactrlsub B\isactrlsub r\isactrlsub a\isactrlsub k\isactrlsub e\isactrlsub P\isactrlsub a\isactrlsub d\ option\ option{\isacharparenright}{\kern0pt}\ Set{\isachardoublequoteclose}}%
\SNIP{type_synonym:Set-CAD-Model-0}{%
\setisabellecontext{Brake{\isacharunderscore}{\kern0pt}System}%
\isakeywordONE{type{\isacharunderscore}{\kern0pt}synonym}\isamarkupfalse%
\ Set{\isacharunderscore}{\kern0pt}CAD{\isacharunderscore}{\kern0pt}Model\ \ \ \ \ \ \ \ {\isacharequal}{\kern0pt}\ {\isachardoublequoteopen}{\isacharparenleft}{\kern0pt}{\isasymAA}{\isacharcomma}{\kern0pt}\ {\isasymT}\isactrlsub C\isactrlsub A\isactrlsub D\isactrlsub {\isacharunderscore}{\kern0pt}\isactrlsub M\isactrlsub o\isactrlsub d\isactrlsub e\isactrlsub l\ option\ option{\isacharparenright}{\kern0pt}\ Set{\isachardoublequoteclose}}%
\SNIP{type_synonym:Set-Namespace-0}{%
\setisabellecontext{Brake{\isacharunderscore}{\kern0pt}System}%
\isakeywordONE{type{\isacharunderscore}{\kern0pt}synonym}\isamarkupfalse%
\ Set{\isacharunderscore}{\kern0pt}Namespace\ \ \ \ \ \ \ \ \ \ {\isacharequal}{\kern0pt}\ {\isachardoublequoteopen}{\isacharparenleft}{\kern0pt}{\isasymAA}{\isacharcomma}{\kern0pt}\ {\isasymT}\isactrlsub N\isactrlsub a\isactrlsub m\isactrlsub e\isactrlsub s\isactrlsub p\isactrlsub a\isactrlsub c\isactrlsub e\ option\ option{\isacharparenright}{\kern0pt}\ Set{\isachardoublequoteclose}}%
\SNIP{type_synonym:Set-Parameter-0}{%
\setisabellecontext{Brake{\isacharunderscore}{\kern0pt}System}%
\isakeywordONE{type{\isacharunderscore}{\kern0pt}synonym}\isamarkupfalse%
\ Set{\isacharunderscore}{\kern0pt}Parameter\ \ \ \ \ \ \ \ \ \ {\isacharequal}{\kern0pt}\ {\isachardoublequoteopen}{\isacharparenleft}{\kern0pt}{\isasymAA}{\isacharcomma}{\kern0pt}\ {\isasymT}\isactrlsub P\isactrlsub a\isactrlsub r\isactrlsub a\isactrlsub m\isactrlsub e\isactrlsub t\isactrlsub e\isactrlsub r\ option\ option{\isacharparenright}{\kern0pt}\ Set{\isachardoublequoteclose}}%
\SNIP{type_synonym:Set-NumericParameter-0}{%
\setisabellecontext{Brake{\isacharunderscore}{\kern0pt}System}%
\isakeywordONE{type{\isacharunderscore}{\kern0pt}synonym}\isamarkupfalse%
\ Set{\isacharunderscore}{\kern0pt}NumericParameter\ {\isacharequal}{\kern0pt}\isanewline}%
\SNIP{type_synonym:Set-NumericParameter-1}{%
\ \ {\isachardoublequoteopen}{\isacharparenleft}{\kern0pt}{\isasymAA}{\isacharcomma}{\kern0pt}\ {\isasymT}\isactrlsub N\isactrlsub u\isactrlsub m\isactrlsub e\isactrlsub r\isactrlsub i\isactrlsub c\isactrlsub P\isactrlsub a\isactrlsub r\isactrlsub a\isactrlsub m\isactrlsub e\isactrlsub t\isactrlsub e\isactrlsub r\ option\ option{\isacharparenright}{\kern0pt}\ Set{\isachardoublequoteclose}}%
\SNIP{type_synonym:Set-StringParameter-0}{%
\setisabellecontext{Brake{\isacharunderscore}{\kern0pt}System}%
\isakeywordONE{type{\isacharunderscore}{\kern0pt}synonym}\isamarkupfalse%
\ Set{\isacharunderscore}{\kern0pt}StringParameter\ \ {\isacharequal}{\kern0pt}\ {\isachardoublequoteopen}{\isacharparenleft}{\kern0pt}{\isasymAA}{\isacharcomma}{\kern0pt}\ {\isasymT}\isactrlsub S\isactrlsub t\isactrlsub r\isactrlsub i\isactrlsub n\isactrlsub g\isactrlsub P\isactrlsub a\isactrlsub r\isactrlsub a\isactrlsub m\isactrlsub e\isactrlsub t\isactrlsub e\isactrlsub r\ option\ option{\isacharparenright}{\kern0pt}\ Set{\isachardoublequoteclose}}%
\SNIP{type_synonym:Set-BooleanParameter-0}{%
\setisabellecontext{Brake{\isacharunderscore}{\kern0pt}System}%
\isakeywordONE{type{\isacharunderscore}{\kern0pt}synonym}\isamarkupfalse%
\ Set{\isacharunderscore}{\kern0pt}BooleanParameter\ {\isacharequal}{\kern0pt}\isanewline}%
\SNIP{type_synonym:Set-BooleanParameter-1}{%
\ \ {\isachardoublequoteopen}{\isacharparenleft}{\kern0pt}{\isasymAA}{\isacharcomma}{\kern0pt}\ {\isasymT}\isactrlsub B\isactrlsub o\isactrlsub o\isactrlsub l\isactrlsub e\isactrlsub a\isactrlsub n\isactrlsub P\isactrlsub a\isactrlsub r\isactrlsub a\isactrlsub m\isactrlsub e\isactrlsub t\isactrlsub e\isactrlsub r\ option\ option{\isacharparenright}{\kern0pt}\ Set{\isachardoublequoteclose}}%
\SNIP{subsection:c3b1fc-0}{%
\setisabellecontext{Brake{\isacharunderscore}{\kern0pt}System}%
\isadelimdocument
\endisadelimdocument
\isatagdocument
Type Object IDs\isamarkuptrue%
\endisatagdocument
\isadelimdocument
\endisadelimdocument
}%
\SNIP{instantiation:-BrakeSystem-0}{%
\setisabellecontext{Brake{\isacharunderscore}{\kern0pt}System}%
\isakeywordONE{instantiation}\isamarkupfalse%
\ {\isasymT}\isactrlsub B\isactrlsub r\isactrlsub a\isactrlsub k\isactrlsub e\isactrlsub S\isactrlsub y\isactrlsub s\isactrlsub t\isactrlsub e\isactrlsub m\ {\isacharcolon}{\kern0pt}{\isacharcolon}{\kern0pt}\ object\isanewline}%
\SNIP{instantiation:-BrakeSystem-1}{%
\isakeywordTWO{begin}}%
\SNIP{definition:oid-of--BrakeSystem-0}{%
\setisabellecontext{Brake{\isacharunderscore}{\kern0pt}System}%
\isakeywordONE{definition}\isamarkupfalse%
\ oid{\isacharunderscore}{\kern0pt}of{\isacharunderscore}{\kern0pt}{\isasymT}\isactrlsub B\isactrlsub r\isactrlsub a\isactrlsub k\isactrlsub e\isactrlsub S\isactrlsub y\isactrlsub s\isactrlsub t\isactrlsub e\isactrlsub m{\isacharbrackleft}{\kern0pt}code{\isacharunderscore}{\kern0pt}unfold{\isacharbrackright}{\kern0pt}{\isacharcolon}{\kern0pt}\ {\isachardoublequoteopen}oid{\isacharunderscore}{\kern0pt}of\ {\isasymequiv}\ brakesystem\isactrlsub o\isactrlsub i\isactrlsub d{\isachardoublequoteclose}}%
\SNIP{instance:acb190-0}{%
\setisabellecontext{Brake{\isacharunderscore}{\kern0pt}System}%
\isakeywordONE{instance}\isamarkupfalse%
\isadelimproof
\ \endisadelimproof
\isatagproof
\isakeywordONE{{\isachardot}{\kern0pt}{\isachardot}{\kern0pt}}\isamarkupfalse%
\endisatagproof
\isadelimproof
\endisadelimproof
}%
\SNIP{end:8dea1c-0}{%
\setisabellecontext{Brake{\isacharunderscore}{\kern0pt}System}%
\isakeywordTWO{end}\isamarkupfalse%
}%
\SNIP{instantiation:-BrakeComponent-0}{%
\setisabellecontext{Brake{\isacharunderscore}{\kern0pt}System}%
\isakeywordONE{instantiation}\isamarkupfalse%
\ {\isasymT}\isactrlsub B\isactrlsub r\isactrlsub a\isactrlsub k\isactrlsub e\isactrlsub C\isactrlsub o\isactrlsub m\isactrlsub p\isactrlsub o\isactrlsub n\isactrlsub e\isactrlsub n\isactrlsub t\ {\isacharcolon}{\kern0pt}{\isacharcolon}{\kern0pt}\ object\isanewline}%
\SNIP{instantiation:-BrakeComponent-1}{%
\isakeywordTWO{begin}}%
\SNIP{definition:oid-of--BrakeComponent-0}{%
\setisabellecontext{Brake{\isacharunderscore}{\kern0pt}System}%
\isakeywordONE{definition}\isamarkupfalse%
\ oid{\isacharunderscore}{\kern0pt}of{\isacharunderscore}{\kern0pt}{\isasymT}\isactrlsub B\isactrlsub r\isactrlsub a\isactrlsub k\isactrlsub e\isactrlsub C\isactrlsub o\isactrlsub m\isactrlsub p\isactrlsub o\isactrlsub n\isactrlsub e\isactrlsub n\isactrlsub t{\isacharbrackleft}{\kern0pt}code{\isacharunderscore}{\kern0pt}unfold{\isacharbrackright}{\kern0pt}{\isacharcolon}{\kern0pt}\ {\isachardoublequoteopen}oid{\isacharunderscore}{\kern0pt}of\ {\isasymequiv}\ brakecomponent\isactrlsub o\isactrlsub i\isactrlsub d{\isachardoublequoteclose}}%
\SNIP{instance:acb190-0}{%
\setisabellecontext{Brake{\isacharunderscore}{\kern0pt}System}%
\isakeywordONE{instance}\isamarkupfalse%
\isadelimproof
\ \endisadelimproof
\isatagproof
\isakeywordONE{{\isachardot}{\kern0pt}{\isachardot}{\kern0pt}}\isamarkupfalse%
\endisatagproof
\isadelimproof
\endisadelimproof
}%
\SNIP{end:8dea1c-0}{%
\setisabellecontext{Brake{\isacharunderscore}{\kern0pt}System}%
\isakeywordTWO{end}\isamarkupfalse%
}%
\SNIP{instantiation:-ABSSensor-0}{%
\setisabellecontext{Brake{\isacharunderscore}{\kern0pt}System}%
\isakeywordONE{instantiation}\isamarkupfalse%
\ {\isasymT}\isactrlsub A\isactrlsub B\isactrlsub S\isactrlsub S\isactrlsub e\isactrlsub n\isactrlsub s\isactrlsub o\isactrlsub r\ {\isacharcolon}{\kern0pt}{\isacharcolon}{\kern0pt}\ object\isanewline}%
\SNIP{instantiation:-ABSSensor-1}{%
\isakeywordTWO{begin}}%
\SNIP{definition:oid-of--ABSSensor-0}{%
\setisabellecontext{Brake{\isacharunderscore}{\kern0pt}System}%
\isakeywordONE{definition}\isamarkupfalse%
\ oid{\isacharunderscore}{\kern0pt}of{\isacharunderscore}{\kern0pt}{\isasymT}\isactrlsub A\isactrlsub B\isactrlsub S\isactrlsub S\isactrlsub e\isactrlsub n\isactrlsub s\isactrlsub o\isactrlsub r{\isacharbrackleft}{\kern0pt}code{\isacharunderscore}{\kern0pt}unfold{\isacharbrackright}{\kern0pt}{\isacharcolon}{\kern0pt}\ {\isachardoublequoteopen}oid{\isacharunderscore}{\kern0pt}of\ {\isasymequiv}\ abssensor\isactrlsub o\isactrlsub i\isactrlsub d{\isachardoublequoteclose}}%
\SNIP{instance:acb190-0}{%
\setisabellecontext{Brake{\isacharunderscore}{\kern0pt}System}%
\isakeywordONE{instance}\isamarkupfalse%
\isadelimproof
\ \endisadelimproof
\isatagproof
\isakeywordONE{{\isachardot}{\kern0pt}{\isachardot}{\kern0pt}}\isamarkupfalse%
\endisatagproof
\isadelimproof
\endisadelimproof
}%
\SNIP{end:8dea1c-0}{%
\setisabellecontext{Brake{\isacharunderscore}{\kern0pt}System}%
\isakeywordTWO{end}\isamarkupfalse%
}%
\SNIP{instantiation:-BrakeCaliper-0}{%
\setisabellecontext{Brake{\isacharunderscore}{\kern0pt}System}%
\isakeywordONE{instantiation}\isamarkupfalse%
\ {\isasymT}\isactrlsub B\isactrlsub r\isactrlsub a\isactrlsub k\isactrlsub e\isactrlsub C\isactrlsub a\isactrlsub l\isactrlsub i\isactrlsub p\isactrlsub e\isactrlsub r\ {\isacharcolon}{\kern0pt}{\isacharcolon}{\kern0pt}\ object\isanewline}%
\SNIP{instantiation:-BrakeCaliper-1}{%
\isakeywordTWO{begin}}%
\SNIP{definition:oid-of--BrakeCaliper-0}{%
\setisabellecontext{Brake{\isacharunderscore}{\kern0pt}System}%
\isakeywordONE{definition}\isamarkupfalse%
\ oid{\isacharunderscore}{\kern0pt}of{\isacharunderscore}{\kern0pt}{\isasymT}\isactrlsub B\isactrlsub r\isactrlsub a\isactrlsub k\isactrlsub e\isactrlsub C\isactrlsub a\isactrlsub l\isactrlsub i\isactrlsub p\isactrlsub e\isactrlsub r{\isacharbrackleft}{\kern0pt}code{\isacharunderscore}{\kern0pt}unfold{\isacharbrackright}{\kern0pt}{\isacharcolon}{\kern0pt}\ {\isachardoublequoteopen}oid{\isacharunderscore}{\kern0pt}of\ {\isasymequiv}\ brakecaliper\isactrlsub o\isactrlsub i\isactrlsub d{\isachardoublequoteclose}}%
\SNIP{instance:acb190-0}{%
\setisabellecontext{Brake{\isacharunderscore}{\kern0pt}System}%
\isakeywordONE{instance}\isamarkupfalse%
\isadelimproof
\ \endisadelimproof
\isatagproof
\isakeywordONE{{\isachardot}{\kern0pt}{\isachardot}{\kern0pt}}\isamarkupfalse%
\endisatagproof
\isadelimproof
\endisadelimproof
}%
\SNIP{end:8dea1c-0}{%
\setisabellecontext{Brake{\isacharunderscore}{\kern0pt}System}%
\isakeywordTWO{end}\isamarkupfalse%
}%
\SNIP{instantiation:-BrakeHose-0}{%
\setisabellecontext{Brake{\isacharunderscore}{\kern0pt}System}%
\isakeywordONE{instantiation}\isamarkupfalse%
\ {\isasymT}\isactrlsub B\isactrlsub r\isactrlsub a\isactrlsub k\isactrlsub e\isactrlsub H\isactrlsub o\isactrlsub s\isactrlsub e\ {\isacharcolon}{\kern0pt}{\isacharcolon}{\kern0pt}\ object\isanewline}%
\SNIP{instantiation:-BrakeHose-1}{%
\isakeywordTWO{begin}}%
\SNIP{definition:oid-of--BrakeHose-0}{%
\setisabellecontext{Brake{\isacharunderscore}{\kern0pt}System}%
\isakeywordONE{definition}\isamarkupfalse%
\ oid{\isacharunderscore}{\kern0pt}of{\isacharunderscore}{\kern0pt}{\isasymT}\isactrlsub B\isactrlsub r\isactrlsub a\isactrlsub k\isactrlsub e\isactrlsub H\isactrlsub o\isactrlsub s\isactrlsub e{\isacharbrackleft}{\kern0pt}code{\isacharunderscore}{\kern0pt}unfold{\isacharbrackright}{\kern0pt}{\isacharcolon}{\kern0pt}\ {\isachardoublequoteopen}oid{\isacharunderscore}{\kern0pt}of\ {\isasymequiv}\ brakehose\isactrlsub o\isactrlsub i\isactrlsub d{\isachardoublequoteclose}}%
\SNIP{instance:acb190-0}{%
\setisabellecontext{Brake{\isacharunderscore}{\kern0pt}System}%
\isakeywordONE{instance}\isamarkupfalse%
\isadelimproof
\ \endisadelimproof
\isatagproof
\isakeywordONE{{\isachardot}{\kern0pt}{\isachardot}{\kern0pt}}\isamarkupfalse%
\endisatagproof
\isadelimproof
\endisadelimproof
}%
\SNIP{end:8dea1c-0}{%
\setisabellecontext{Brake{\isacharunderscore}{\kern0pt}System}%
\isakeywordTWO{end}\isamarkupfalse%
}%
\SNIP{instantiation:-BrakeDisk-0}{%
\setisabellecontext{Brake{\isacharunderscore}{\kern0pt}System}%
\isakeywordONE{instantiation}\isamarkupfalse%
\ {\isasymT}\isactrlsub B\isactrlsub r\isactrlsub a\isactrlsub k\isactrlsub e\isactrlsub D\isactrlsub i\isactrlsub s\isactrlsub k\ {\isacharcolon}{\kern0pt}{\isacharcolon}{\kern0pt}\ object\isanewline}%
\SNIP{instantiation:-BrakeDisk-1}{%
\isakeywordTWO{begin}}%
\SNIP{definition:oid-of--BrakeDisk-0}{%
\setisabellecontext{Brake{\isacharunderscore}{\kern0pt}System}%
\isakeywordONE{definition}\isamarkupfalse%
\ oid{\isacharunderscore}{\kern0pt}of{\isacharunderscore}{\kern0pt}{\isasymT}\isactrlsub B\isactrlsub r\isactrlsub a\isactrlsub k\isactrlsub e\isactrlsub D\isactrlsub i\isactrlsub s\isactrlsub k{\isacharbrackleft}{\kern0pt}code{\isacharunderscore}{\kern0pt}unfold{\isacharbrackright}{\kern0pt}{\isacharcolon}{\kern0pt}\ {\isachardoublequoteopen}oid{\isacharunderscore}{\kern0pt}of\ {\isasymequiv}\ brakedisk\isactrlsub o\isactrlsub i\isactrlsub d{\isachardoublequoteclose}}%
\SNIP{instance:acb190-0}{%
\setisabellecontext{Brake{\isacharunderscore}{\kern0pt}System}%
\isakeywordONE{instance}\isamarkupfalse%
\isadelimproof
\ \endisadelimproof
\isatagproof
\isakeywordONE{{\isachardot}{\kern0pt}{\isachardot}{\kern0pt}}\isamarkupfalse%
\endisatagproof
\isadelimproof
\endisadelimproof
}%
\SNIP{end:8dea1c-0}{%
\setisabellecontext{Brake{\isacharunderscore}{\kern0pt}System}%
\isakeywordTWO{end}\isamarkupfalse%
}%
\SNIP{instantiation:-BrakePad-0}{%
\setisabellecontext{Brake{\isacharunderscore}{\kern0pt}System}%
\isakeywordONE{instantiation}\isamarkupfalse%
\ {\isasymT}\isactrlsub B\isactrlsub r\isactrlsub a\isactrlsub k\isactrlsub e\isactrlsub P\isactrlsub a\isactrlsub d\ {\isacharcolon}{\kern0pt}{\isacharcolon}{\kern0pt}\ object\isanewline}%
\SNIP{instantiation:-BrakePad-1}{%
\isakeywordTWO{begin}}%
\SNIP{definition:oid-of--BrakePad-0}{%
\setisabellecontext{Brake{\isacharunderscore}{\kern0pt}System}%
\isakeywordONE{definition}\isamarkupfalse%
\ oid{\isacharunderscore}{\kern0pt}of{\isacharunderscore}{\kern0pt}{\isasymT}\isactrlsub B\isactrlsub r\isactrlsub a\isactrlsub k\isactrlsub e\isactrlsub P\isactrlsub a\isactrlsub d{\isacharbrackleft}{\kern0pt}code{\isacharunderscore}{\kern0pt}unfold{\isacharbrackright}{\kern0pt}{\isacharcolon}{\kern0pt}\ {\isachardoublequoteopen}oid{\isacharunderscore}{\kern0pt}of\ {\isasymequiv}\ brakepad\isactrlsub o\isactrlsub i\isactrlsub d{\isachardoublequoteclose}}%
\SNIP{instance:acb190-0}{%
\setisabellecontext{Brake{\isacharunderscore}{\kern0pt}System}%
\isakeywordONE{instance}\isamarkupfalse%
\isadelimproof
\ \endisadelimproof
\isatagproof
\isakeywordONE{{\isachardot}{\kern0pt}{\isachardot}{\kern0pt}}\isamarkupfalse%
\endisatagproof
\isadelimproof
\endisadelimproof
}%
\SNIP{end:8dea1c-0}{%
\setisabellecontext{Brake{\isacharunderscore}{\kern0pt}System}%
\isakeywordTWO{end}\isamarkupfalse%
}%
\SNIP{instantiation:-CAD-Model-0}{%
\setisabellecontext{Brake{\isacharunderscore}{\kern0pt}System}%
\isakeywordONE{instantiation}\isamarkupfalse%
\ {\isasymT}\isactrlsub C\isactrlsub A\isactrlsub D\isactrlsub {\isacharunderscore}{\kern0pt}\isactrlsub M\isactrlsub o\isactrlsub d\isactrlsub e\isactrlsub l\ {\isacharcolon}{\kern0pt}{\isacharcolon}{\kern0pt}\ object\isanewline}%
\SNIP{instantiation:-CAD-Model-1}{%
\isakeywordTWO{begin}}%
\SNIP{definition:oid-of--CAD-Model-0}{%
\setisabellecontext{Brake{\isacharunderscore}{\kern0pt}System}%
\isakeywordONE{definition}\isamarkupfalse%
\ oid{\isacharunderscore}{\kern0pt}of{\isacharunderscore}{\kern0pt}{\isasymT}\isactrlsub C\isactrlsub A\isactrlsub D\isactrlsub {\isacharunderscore}{\kern0pt}\isactrlsub M\isactrlsub o\isactrlsub d\isactrlsub e\isactrlsub l{\isacharbrackleft}{\kern0pt}code{\isacharunderscore}{\kern0pt}unfold{\isacharbrackright}{\kern0pt}{\isacharcolon}{\kern0pt}\ {\isachardoublequoteopen}oid{\isacharunderscore}{\kern0pt}of\ {\isasymequiv}\ cad{\isacharunderscore}{\kern0pt}model\isactrlsub o\isactrlsub i\isactrlsub d{\isachardoublequoteclose}}%
\SNIP{instance:acb190-0}{%
\setisabellecontext{Brake{\isacharunderscore}{\kern0pt}System}%
\isakeywordONE{instance}\isamarkupfalse%
\isadelimproof
\ \endisadelimproof
\isatagproof
\isakeywordONE{{\isachardot}{\kern0pt}{\isachardot}{\kern0pt}}\isamarkupfalse%
\endisatagproof
\isadelimproof
\endisadelimproof
}%
\SNIP{end:8dea1c-0}{%
\setisabellecontext{Brake{\isacharunderscore}{\kern0pt}System}%
\isakeywordTWO{end}\isamarkupfalse%
}%
\SNIP{instantiation:-Namespace-0}{%
\setisabellecontext{Brake{\isacharunderscore}{\kern0pt}System}%
\isakeywordONE{instantiation}\isamarkupfalse%
\ {\isasymT}\isactrlsub N\isactrlsub a\isactrlsub m\isactrlsub e\isactrlsub s\isactrlsub p\isactrlsub a\isactrlsub c\isactrlsub e\ {\isacharcolon}{\kern0pt}{\isacharcolon}{\kern0pt}\ object\isanewline}%
\SNIP{instantiation:-Namespace-1}{%
\isakeywordTWO{begin}}%
\SNIP{definition:oid-of--Namespace-0}{%
\setisabellecontext{Brake{\isacharunderscore}{\kern0pt}System}%
\isakeywordONE{definition}\isamarkupfalse%
\ oid{\isacharunderscore}{\kern0pt}of{\isacharunderscore}{\kern0pt}{\isasymT}\isactrlsub N\isactrlsub a\isactrlsub m\isactrlsub e\isactrlsub s\isactrlsub p\isactrlsub a\isactrlsub c\isactrlsub e{\isacharbrackleft}{\kern0pt}code{\isacharunderscore}{\kern0pt}unfold{\isacharbrackright}{\kern0pt}{\isacharcolon}{\kern0pt}\ {\isachardoublequoteopen}oid{\isacharunderscore}{\kern0pt}of\ {\isasymequiv}\ namespace\isactrlsub o\isactrlsub i\isactrlsub d{\isachardoublequoteclose}}%
\SNIP{instance:acb190-0}{%
\setisabellecontext{Brake{\isacharunderscore}{\kern0pt}System}%
\isakeywordONE{instance}\isamarkupfalse%
\isadelimproof
\ \endisadelimproof
\isatagproof
\isakeywordONE{{\isachardot}{\kern0pt}{\isachardot}{\kern0pt}}\isamarkupfalse%
\endisatagproof
\isadelimproof
\endisadelimproof
}%
\SNIP{end:8dea1c-0}{%
\setisabellecontext{Brake{\isacharunderscore}{\kern0pt}System}%
\isakeywordTWO{end}\isamarkupfalse%
}%
\SNIP{instantiation:-Parameter-0}{%
\setisabellecontext{Brake{\isacharunderscore}{\kern0pt}System}%
\isakeywordONE{instantiation}\isamarkupfalse%
\ {\isasymT}\isactrlsub P\isactrlsub a\isactrlsub r\isactrlsub a\isactrlsub m\isactrlsub e\isactrlsub t\isactrlsub e\isactrlsub r\ {\isacharcolon}{\kern0pt}{\isacharcolon}{\kern0pt}\ object\isanewline}%
\SNIP{instantiation:-Parameter-1}{%
\isakeywordTWO{begin}}%
\SNIP{definition:oid-of--Parameter-0}{%
\setisabellecontext{Brake{\isacharunderscore}{\kern0pt}System}%
\isakeywordONE{definition}\isamarkupfalse%
\ oid{\isacharunderscore}{\kern0pt}of{\isacharunderscore}{\kern0pt}{\isasymT}\isactrlsub P\isactrlsub a\isactrlsub r\isactrlsub a\isactrlsub m\isactrlsub e\isactrlsub t\isactrlsub e\isactrlsub r{\isacharbrackleft}{\kern0pt}code{\isacharunderscore}{\kern0pt}unfold{\isacharbrackright}{\kern0pt}{\isacharcolon}{\kern0pt}\ {\isachardoublequoteopen}oid{\isacharunderscore}{\kern0pt}of\ {\isasymequiv}\ parameter\isactrlsub o\isactrlsub i\isactrlsub d{\isachardoublequoteclose}}%
\SNIP{instance:acb190-0}{%
\setisabellecontext{Brake{\isacharunderscore}{\kern0pt}System}%
\isakeywordONE{instance}\isamarkupfalse%
\isadelimproof
\ \endisadelimproof
\isatagproof
\isakeywordONE{{\isachardot}{\kern0pt}{\isachardot}{\kern0pt}}\isamarkupfalse%
\endisatagproof
\isadelimproof
\endisadelimproof
}%
\SNIP{end:8dea1c-0}{%
\setisabellecontext{Brake{\isacharunderscore}{\kern0pt}System}%
\isakeywordTWO{end}\isamarkupfalse%
}%
\SNIP{instantiation:-NumericParameter-0}{%
\setisabellecontext{Brake{\isacharunderscore}{\kern0pt}System}%
\isakeywordONE{instantiation}\isamarkupfalse%
\ {\isasymT}\isactrlsub N\isactrlsub u\isactrlsub m\isactrlsub e\isactrlsub r\isactrlsub i\isactrlsub c\isactrlsub P\isactrlsub a\isactrlsub r\isactrlsub a\isactrlsub m\isactrlsub e\isactrlsub t\isactrlsub e\isactrlsub r\ {\isacharcolon}{\kern0pt}{\isacharcolon}{\kern0pt}\ object\isanewline}%
\SNIP{instantiation:-NumericParameter-1}{%
\isakeywordTWO{begin}}%
\SNIP{definition:oid-of--NumericParameter-0}{%
\setisabellecontext{Brake{\isacharunderscore}{\kern0pt}System}%
\isakeywordONE{definition}\isamarkupfalse%
\ oid{\isacharunderscore}{\kern0pt}of{\isacharunderscore}{\kern0pt}{\isasymT}\isactrlsub N\isactrlsub u\isactrlsub m\isactrlsub e\isactrlsub r\isactrlsub i\isactrlsub c\isactrlsub P\isactrlsub a\isactrlsub r\isactrlsub a\isactrlsub m\isactrlsub e\isactrlsub t\isactrlsub e\isactrlsub r{\isacharbrackleft}{\kern0pt}code{\isacharunderscore}{\kern0pt}unfold{\isacharbrackright}{\kern0pt}{\isacharcolon}{\kern0pt}\ {\isachardoublequoteopen}oid{\isacharunderscore}{\kern0pt}of\ {\isasymequiv}\ numericparameter\isactrlsub o\isactrlsub i\isactrlsub d{\isachardoublequoteclose}}%
\SNIP{instance:acb190-0}{%
\setisabellecontext{Brake{\isacharunderscore}{\kern0pt}System}%
\isakeywordONE{instance}\isamarkupfalse%
\isadelimproof
\ \endisadelimproof
\isatagproof
\isakeywordONE{{\isachardot}{\kern0pt}{\isachardot}{\kern0pt}}\isamarkupfalse%
\endisatagproof
\isadelimproof
\endisadelimproof
}%
\SNIP{end:8dea1c-0}{%
\setisabellecontext{Brake{\isacharunderscore}{\kern0pt}System}%
\isakeywordTWO{end}\isamarkupfalse%
}%
\SNIP{instantiation:-StringParameter-0}{%
\setisabellecontext{Brake{\isacharunderscore}{\kern0pt}System}%
\isakeywordONE{instantiation}\isamarkupfalse%
\ {\isasymT}\isactrlsub S\isactrlsub t\isactrlsub r\isactrlsub i\isactrlsub n\isactrlsub g\isactrlsub P\isactrlsub a\isactrlsub r\isactrlsub a\isactrlsub m\isactrlsub e\isactrlsub t\isactrlsub e\isactrlsub r\ {\isacharcolon}{\kern0pt}{\isacharcolon}{\kern0pt}\ object\isanewline}%
\SNIP{instantiation:-StringParameter-1}{%
\isakeywordTWO{begin}}%
\SNIP{definition:oid-of--StringParameter-0}{%
\setisabellecontext{Brake{\isacharunderscore}{\kern0pt}System}%
\isakeywordONE{definition}\isamarkupfalse%
\ oid{\isacharunderscore}{\kern0pt}of{\isacharunderscore}{\kern0pt}{\isasymT}\isactrlsub S\isactrlsub t\isactrlsub r\isactrlsub i\isactrlsub n\isactrlsub g\isactrlsub P\isactrlsub a\isactrlsub r\isactrlsub a\isactrlsub m\isactrlsub e\isactrlsub t\isactrlsub e\isactrlsub r{\isacharbrackleft}{\kern0pt}code{\isacharunderscore}{\kern0pt}unfold{\isacharbrackright}{\kern0pt}{\isacharcolon}{\kern0pt}\ {\isachardoublequoteopen}oid{\isacharunderscore}{\kern0pt}of\ {\isasymequiv}\ stringparameter\isactrlsub o\isactrlsub i\isactrlsub d{\isachardoublequoteclose}}%
\SNIP{instance:acb190-0}{%
\setisabellecontext{Brake{\isacharunderscore}{\kern0pt}System}%
\isakeywordONE{instance}\isamarkupfalse%
\isadelimproof
\ \endisadelimproof
\isatagproof
\isakeywordONE{{\isachardot}{\kern0pt}{\isachardot}{\kern0pt}}\isamarkupfalse%
\endisatagproof
\isadelimproof
\endisadelimproof
}%
\SNIP{end:8dea1c-0}{%
\setisabellecontext{Brake{\isacharunderscore}{\kern0pt}System}%
\isakeywordTWO{end}\isamarkupfalse%
}%
\SNIP{instantiation:-BooleanParameter-0}{%
\setisabellecontext{Brake{\isacharunderscore}{\kern0pt}System}%
\isakeywordONE{instantiation}\isamarkupfalse%
\ {\isasymT}\isactrlsub B\isactrlsub o\isactrlsub o\isactrlsub l\isactrlsub e\isactrlsub a\isactrlsub n\isactrlsub P\isactrlsub a\isactrlsub r\isactrlsub a\isactrlsub m\isactrlsub e\isactrlsub t\isactrlsub e\isactrlsub r\ {\isacharcolon}{\kern0pt}{\isacharcolon}{\kern0pt}\ object\isanewline}%
\SNIP{instantiation:-BooleanParameter-1}{%
\isakeywordTWO{begin}}%
\SNIP{definition:oid-of--BooleanParameter-0}{%
\setisabellecontext{Brake{\isacharunderscore}{\kern0pt}System}%
\isakeywordONE{definition}\isamarkupfalse%
\ oid{\isacharunderscore}{\kern0pt}of{\isacharunderscore}{\kern0pt}{\isasymT}\isactrlsub B\isactrlsub o\isactrlsub o\isactrlsub l\isactrlsub e\isactrlsub a\isactrlsub n\isactrlsub P\isactrlsub a\isactrlsub r\isactrlsub a\isactrlsub m\isactrlsub e\isactrlsub t\isactrlsub e\isactrlsub r{\isacharbrackleft}{\kern0pt}code{\isacharunderscore}{\kern0pt}unfold{\isacharbrackright}{\kern0pt}{\isacharcolon}{\kern0pt}\ {\isachardoublequoteopen}oid{\isacharunderscore}{\kern0pt}of\ {\isasymequiv}\ booleanparameter\isactrlsub o\isactrlsub i\isactrlsub d{\isachardoublequoteclose}}%
\SNIP{instance:acb190-0}{%
\setisabellecontext{Brake{\isacharunderscore}{\kern0pt}System}%
\isakeywordONE{instance}\isamarkupfalse%
\isadelimproof
\ \endisadelimproof
\isatagproof
\isakeywordONE{{\isachardot}{\kern0pt}{\isachardot}{\kern0pt}}\isamarkupfalse%
\endisatagproof
\isadelimproof
\endisadelimproof
}%
\SNIP{end:8dea1c-0}{%
\setisabellecontext{Brake{\isacharunderscore}{\kern0pt}System}%
\isakeywordTWO{end}\isamarkupfalse%
}%
\SNIP{instantiation:--0}{%
\setisabellecontext{Brake{\isacharunderscore}{\kern0pt}System}%
\isakeywordONE{instantiation}\isamarkupfalse%
\ {\isasymAA}\ {\isacharcolon}{\kern0pt}{\isacharcolon}{\kern0pt}\ object\isanewline}%
\SNIP{instantiation:--1}{%
\isakeywordTWO{begin}}%
\SNIP{definition:oid--0}{%
\setisabellecontext{Brake{\isacharunderscore}{\kern0pt}System}%
\isakeywordONE{definition}\isamarkupfalse%
\ oid\isactrlsub {\isasymAA}{\isacharbrackleft}{\kern0pt}code{\isacharunderscore}{\kern0pt}unfold{\isacharbrackright}{\kern0pt}{\isacharcolon}{\kern0pt}\isanewline}%
\SNIP{definition:oid--1}{%
\ \ \ \ {\isachardoublequoteopen}oid{\isacharunderscore}{\kern0pt}of\ x\ {\isasymequiv}\isanewline}%
\SNIP{definition:oid--2}{%
\ \ {\isacharparenleft}{\kern0pt}case\ x\ of\isanewline}%
\SNIP{definition:oid--3}{%
\ \ \ \ in\isactrlsub B\isactrlsub r\isactrlsub a\isactrlsub k\isactrlsub e\isactrlsub S\isactrlsub y\isactrlsub s\isactrlsub t\isactrlsub e\isactrlsub m\ brakesystem\ {\isasymRightarrow}\ brakesystem\isactrlsub o\isactrlsub i\isactrlsub d\ brakesystem\ {\isacharbar}{\kern0pt}\isanewline}%
\SNIP{definition:oid--4}{%
\ \ \ \ in\isactrlsub B\isactrlsub r\isactrlsub a\isactrlsub k\isactrlsub e\isactrlsub C\isactrlsub o\isactrlsub m\isactrlsub p\isactrlsub o\isactrlsub n\isactrlsub e\isactrlsub n\isactrlsub t\ brakecomponent\ {\isasymRightarrow}\ brakecomponent\isactrlsub o\isactrlsub i\isactrlsub d\ brakecomponent\ {\isacharbar}{\kern0pt}\isanewline}%
\SNIP{definition:oid--5}{%
\ \ \ \ in\isactrlsub A\isactrlsub B\isactrlsub S\isactrlsub S\isactrlsub e\isactrlsub n\isactrlsub s\isactrlsub o\isactrlsub r\ abssensor\ {\isasymRightarrow}\ abssensor\isactrlsub o\isactrlsub i\isactrlsub d\ abssensor\ {\isacharbar}{\kern0pt}\isanewline}%
\SNIP{definition:oid--6}{%
\ \ \ \ in\isactrlsub B\isactrlsub r\isactrlsub a\isactrlsub k\isactrlsub e\isactrlsub C\isactrlsub a\isactrlsub l\isactrlsub i\isactrlsub p\isactrlsub e\isactrlsub r\ brakecaliper\ {\isasymRightarrow}\ brakecaliper\isactrlsub o\isactrlsub i\isactrlsub d\ brakecaliper\ {\isacharbar}{\kern0pt}\isanewline}%
\SNIP{definition:oid--7}{%
\ \ \ \ in\isactrlsub B\isactrlsub r\isactrlsub a\isactrlsub k\isactrlsub e\isactrlsub H\isactrlsub o\isactrlsub s\isactrlsub e\ brakehose\ {\isasymRightarrow}\ brakehose\isactrlsub o\isactrlsub i\isactrlsub d\ brakehose\ {\isacharbar}{\kern0pt}\isanewline}%
\SNIP{definition:oid--8}{%
\ \ \ \ in\isactrlsub B\isactrlsub r\isactrlsub a\isactrlsub k\isactrlsub e\isactrlsub D\isactrlsub i\isactrlsub s\isactrlsub k\ brakedisk\ {\isasymRightarrow}\ brakedisk\isactrlsub o\isactrlsub i\isactrlsub d\ brakedisk\ {\isacharbar}{\kern0pt}\isanewline}%
\SNIP{definition:oid--9}{%
\ \ \ \ in\isactrlsub B\isactrlsub r\isactrlsub a\isactrlsub k\isactrlsub e\isactrlsub P\isactrlsub a\isactrlsub d\ brakepad\ {\isasymRightarrow}\ brakepad\isactrlsub o\isactrlsub i\isactrlsub d\ brakepad\ {\isacharbar}{\kern0pt}\isanewline}%
\SNIP{definition:oid--10}{%
\ \ \ \ in\isactrlsub C\isactrlsub A\isactrlsub D\isactrlsub {\isacharunderscore}{\kern0pt}\isactrlsub M\isactrlsub o\isactrlsub d\isactrlsub e\isactrlsub l\ cad{\isacharunderscore}{\kern0pt}model\ {\isasymRightarrow}\ cad{\isacharunderscore}{\kern0pt}model\isactrlsub o\isactrlsub i\isactrlsub d\ cad{\isacharunderscore}{\kern0pt}model\ {\isacharbar}{\kern0pt}\isanewline}%
\SNIP{definition:oid--11}{%
\ \ \ \ in\isactrlsub N\isactrlsub a\isactrlsub m\isactrlsub e\isactrlsub s\isactrlsub p\isactrlsub a\isactrlsub c\isactrlsub e\ namespace\ {\isasymRightarrow}\ namespace\isactrlsub o\isactrlsub i\isactrlsub d\ namespace\ {\isacharbar}{\kern0pt}\isanewline}%
\SNIP{definition:oid--12}{%
\ \ \ \ in\isactrlsub P\isactrlsub a\isactrlsub r\isactrlsub a\isactrlsub m\isactrlsub e\isactrlsub t\isactrlsub e\isactrlsub r\ parameter\ {\isasymRightarrow}\ parameter\isactrlsub o\isactrlsub i\isactrlsub d\ parameter\ {\isacharbar}{\kern0pt}\isanewline}%
\SNIP{definition:oid--13}{%
\ \ \ \ in\isactrlsub N\isactrlsub u\isactrlsub m\isactrlsub e\isactrlsub r\isactrlsub i\isactrlsub c\isactrlsub P\isactrlsub a\isactrlsub r\isactrlsub a\isactrlsub m\isactrlsub e\isactrlsub t\isactrlsub e\isactrlsub r\ numericparameter\ {\isasymRightarrow}\isanewline}%
\SNIP{definition:oid--14}{%
\ \ \ \ \ \ numericparameter\isactrlsub o\isactrlsub i\isactrlsub d\ numericparameter\ {\isacharbar}{\kern0pt}\isanewline}%
\SNIP{definition:oid--15}{%
\ \ \ \ in\isactrlsub S\isactrlsub t\isactrlsub r\isactrlsub i\isactrlsub n\isactrlsub g\isactrlsub P\isactrlsub a\isactrlsub r\isactrlsub a\isactrlsub m\isactrlsub e\isactrlsub t\isactrlsub e\isactrlsub r\ stringparameter\ {\isasymRightarrow}\ stringparameter\isactrlsub o\isactrlsub i\isactrlsub d\ stringparameter\ {\isacharbar}{\kern0pt}\isanewline}%
\SNIP{definition:oid--16}{%
\ \ \ \ in\isactrlsub B\isactrlsub o\isactrlsub o\isactrlsub l\isactrlsub e\isactrlsub a\isactrlsub n\isactrlsub P\isactrlsub a\isactrlsub r\isactrlsub a\isactrlsub m\isactrlsub e\isactrlsub t\isactrlsub e\isactrlsub r\ booleanparameter\ {\isasymRightarrow}\isanewline}%
\SNIP{definition:oid--17}{%
\ \ \ \ \ \ booleanparameter\isactrlsub o\isactrlsub i\isactrlsub d\ booleanparameter{\isacharparenright}{\kern0pt}{\isachardoublequoteclose}}%
\SNIP{instance:acb190-0}{%
\setisabellecontext{Brake{\isacharunderscore}{\kern0pt}System}%
\isakeywordONE{instance}\isamarkupfalse%
\isadelimproof
\ \endisadelimproof
\isatagproof
\isakeywordONE{{\isachardot}{\kern0pt}{\isachardot}{\kern0pt}}\isamarkupfalse%
\endisatagproof
\isadelimproof
\endisadelimproof
}%
\SNIP{end:8dea1c-0}{%
\setisabellecontext{Brake{\isacharunderscore}{\kern0pt}System}%
\isakeywordTWO{end}\isamarkupfalse%
}%
\SNIP{subsection:32ed6d-0}{%
\setisabellecontext{Brake{\isacharunderscore}{\kern0pt}System}%
\isadelimdocument
\endisadelimdocument
\isatagdocument
Auxiliary OCL Lemma\isamarkuptrue%
\endisatagdocument
\isadelimdocument
\endisadelimdocument
}%
\SNIP{lemma:singleton-set-size-0}{%
\setisabellecontext{Brake{\isacharunderscore}{\kern0pt}System}%
\isakeywordONE{lemma}\isamarkupfalse%
\ singleton{\isacharunderscore}{\kern0pt}set{\isacharunderscore}{\kern0pt}size{\isacharcolon}{\kern0pt}\isanewline}%
\SNIP{lemma:singleton-set-size-1}{%
\ \ \isakeywordTWO{fixes}\isanewline}%
\SNIP{lemma:singleton-set-size-2}{%
\ \ \ \ {\isasymtau}\ {\isacharcolon}{\kern0pt}{\isacharcolon}{\kern0pt}\ {\isachardoublequoteopen}{\isasymAA}\ st{\isachardoublequoteclose}\ \isakeywordTWO{and}\isanewline}%
\SNIP{lemma:singleton-set-size-3}{%
\ \ \ \ a\ {\isacharcolon}{\kern0pt}{\isacharcolon}{\kern0pt}\ {\isachardoublequoteopen}{\isacharprime}{\kern0pt}a{\isachardoublequoteclose}\isanewline}%
\SNIP{lemma:singleton-set-size-4}{%
\ \ \isakeywordTWO{shows}\ {\isachardoublequoteopen}Set{\isacharbraceleft}{\kern0pt}{\isasymlambda}\ {\isacharparenleft}{\kern0pt}{\isacharunderscore}{\kern0pt}\ {\isacharcolon}{\kern0pt}{\isacharcolon}{\kern0pt}\ {\isasymAA}\ st{\isacharparenright}{\kern0pt}{\isachardot}{\kern0pt}\ {\isasymlfloor}{\isasymlfloor}a{\isasymrfloor}{\isasymrfloor}{\isacharbraceright}{\kern0pt}{\isacharminus}{\kern0pt}{\isachargreater}{\kern0pt}size\isactrlsub S\isactrlsub e\isactrlsub t{\isacharparenleft}{\kern0pt}{\isacharparenright}{\kern0pt}\ {\isasymtau}\ {\isacharequal}{\kern0pt}\ {\isasymone}\ {\isasymtau}{\isachardoublequoteclose}\isanewline}%
\SNIP{lemma:singleton-set-size-5}{%
\isadelimproof
\endisadelimproof
\isatagproof
\isakeywordONE{proof}\isamarkupfalse%
\ {\isacharminus}{\kern0pt}%
\endisatagproof
\isanewline}%
\SNIP{lemma:singleton-set-size-6}{%
\isatagproof
\ \ \isakeywordONE{let}\isamarkupfalse%
\ {\isacharquery}{\kern0pt}set\ {\isacharequal}{\kern0pt}\ {\isachardoublequoteopen}{\isasymlceil}{\isasymlceil}Rep{\isacharunderscore}{\kern0pt}Set\isactrlsub b\isactrlsub a\isactrlsub s\isactrlsub e\ {\isacharparenleft}{\kern0pt}Set{\isacharbraceleft}{\kern0pt}{\isasymlambda}\ {\isacharparenleft}{\kern0pt}{\isacharunderscore}{\kern0pt}\ {\isacharcolon}{\kern0pt}{\isacharcolon}{\kern0pt}\ {\isasymAA}\ st{\isacharparenright}{\kern0pt}{\isachardot}{\kern0pt}\ {\isasymlfloor}{\isasymlfloor}a{\isasymrfloor}{\isasymrfloor}{\isacharbraceright}{\kern0pt}\ {\isasymtau}{\isacharparenright}{\kern0pt}{\isasymrceil}{\isasymrceil}{\isachardoublequoteclose}%
\endisatagproof
\isanewline}%
\SNIP{lemma:singleton-set-size-7}{%
\isatagproof
\ \ \isakeywordONE{have}\isamarkupfalse%
\endisatagproof
\isanewline}%
\SNIP{lemma:singleton-set-size-8}{%
\isatagproof
\ \ \ \ {\isachardoublequoteopen}{\isacharquery}{\kern0pt}set\ {\isacharequal}{\kern0pt}\ {\isacharbraceleft}{\kern0pt}{\isasymlfloor}{\isasymlfloor}a{\isasymrfloor}{\isasymrfloor}{\isacharbraceright}{\kern0pt}{\isachardoublequoteclose}\ \isakeywordTWO{and}%
\endisatagproof
\isanewline}%
\SNIP{lemma:singleton-set-size-9}{%
\isatagproof
\ \ \ \ {\isachardoublequoteopen}card\ {\isacharquery}{\kern0pt}set\ {\isacharequal}{\kern0pt}\ {\isadigit{1}}{\isachardoublequoteclose}%
\endisatagproof
\isanewline}%
\SNIP{lemma:singleton-set-size-10}{%
\isatagproof
\ \ \ \ \isakeywordONE{by}\isamarkupfalse%
\ {\isacharparenleft}{\kern0pt}simp{\isacharunderscore}{\kern0pt}all\ add{\isacharcolon}{\kern0pt}\ OclIncluding{\isacharunderscore}{\kern0pt}rep{\isacharunderscore}{\kern0pt}set\ mtSet{\isacharunderscore}{\kern0pt}rep{\isacharunderscore}{\kern0pt}set{\isacharparenright}{\kern0pt}%
\endisatagproof
\isanewline}%
\SNIP{lemma:singleton-set-size-11}{%
\isatagproof
\ \ \isakeywordTHREE{thus}\isamarkupfalse%
\ {\isacharquery}{\kern0pt}thesis%
\endisatagproof
\isanewline}%
\SNIP{lemma:singleton-set-size-12}{%
\isatagproof
\ \ \ \ \isakeywordONE{unfolding}\isamarkupfalse%
\ UML{\isacharunderscore}{\kern0pt}Set{\isachardot}{\kern0pt}OclSize{\isacharunderscore}{\kern0pt}def\ OclInt{\isadigit{1}}{\isacharunderscore}{\kern0pt}def%
\endisatagproof
\isanewline}%
\SNIP{lemma:singleton-set-size-13}{%
\isatagproof
\ \ \ \ \isakeywordONE{by}\isamarkupfalse%
\ simp%
\endisatagproof
\isanewline}%
\SNIP{lemma:singleton-set-size-14}{%
\isatagproof
\isakeywordONE{qed}\isamarkupfalse%
\endisatagproof
\isadelimproof
\endisadelimproof
}%
\SNIP{subsection:2975c6-0}{%
\setisabellecontext{Brake{\isacharunderscore}{\kern0pt}System}%
\isadelimdocument
\endisadelimdocument
\isatagdocument
Strict Equality Instantiation\isamarkuptrue%
\endisatagdocument
\isadelimdocument
\endisadelimdocument
}%
\SNIP{overloading:StrictRefEq-0}{%
\setisabellecontext{Brake{\isacharunderscore}{\kern0pt}System}%
\isakeywordONE{overloading}\isamarkupfalse%
\ StrictRefEq\ {\isasymequiv}\ {\isachardoublequoteopen}StrictRefEq\ {\isacharcolon}{\kern0pt}{\isacharcolon}{\kern0pt}\ {\isacharbrackleft}{\kern0pt}BrakeSystem{\isacharcomma}{\kern0pt}\ BrakeSystem{\isacharbrackright}{\kern0pt}\ {\isasymRightarrow}\ Boolean{\isachardoublequoteclose}\isanewline}%
\SNIP{overloading:StrictRefEq-1}{%
\isakeywordTWO{begin}}%
\SNIP{definition:StrictRefEqObject-BrakeSystem-0}{%
\setisabellecontext{Brake{\isacharunderscore}{\kern0pt}System}%
\isakeywordONE{definition}\isamarkupfalse%
\ StrictRefEq\isactrlsub O\isactrlsub b\isactrlsub j\isactrlsub e\isactrlsub c\isactrlsub t\isactrlsub {\isacharunderscore}{\kern0pt}\isactrlsub B\isactrlsub r\isactrlsub a\isactrlsub k\isactrlsub e\isactrlsub S\isactrlsub y\isactrlsub s\isactrlsub t\isactrlsub e\isactrlsub m{\isacharbrackleft}{\kern0pt}code{\isacharunderscore}{\kern0pt}unfold{\isacharbrackright}{\kern0pt}{\isacharcolon}{\kern0pt}\isanewline}%
\SNIP{definition:StrictRefEqObject-BrakeSystem-1}{%
\ \ \ \ {\isachardoublequoteopen}{\isacharparenleft}{\kern0pt}x{\isacharcolon}{\kern0pt}{\isacharcolon}{\kern0pt}BrakeSystem{\isacharparenright}{\kern0pt}\ {\isasymdoteq}\ y\ {\isasymequiv}\ StrictRefEq\isactrlsub O\isactrlsub b\isactrlsub j\isactrlsub e\isactrlsub c\isactrlsub t\ x\ y{\isachardoublequoteclose}}%
\SNIP{end:8dea1c-0}{%
\setisabellecontext{Brake{\isacharunderscore}{\kern0pt}System}%
\isakeywordTWO{end}\isamarkupfalse%
}%
\SNIP{overloading:StrictRefEq-0}{%
\setisabellecontext{Brake{\isacharunderscore}{\kern0pt}System}%
\isakeywordONE{overloading}\isamarkupfalse%
\ StrictRefEq\ {\isasymequiv}\ {\isachardoublequoteopen}StrictRefEq\ {\isacharcolon}{\kern0pt}{\isacharcolon}{\kern0pt}\isanewline}%
\SNIP{overloading:StrictRefEq-1}{%
\ \ {\isacharbrackleft}{\kern0pt}BrakeComponent{\isacharcomma}{\kern0pt}\ BrakeComponent{\isacharbrackright}{\kern0pt}\ {\isasymRightarrow}\ Boolean{\isachardoublequoteclose}\isanewline}%
\SNIP{overloading:StrictRefEq-2}{%
\isakeywordTWO{begin}}%
\SNIP{definition:StrictRefEqObject-BrakeComponent-0}{%
\setisabellecontext{Brake{\isacharunderscore}{\kern0pt}System}%
\isakeywordONE{definition}\isamarkupfalse%
\ StrictRefEq\isactrlsub O\isactrlsub b\isactrlsub j\isactrlsub e\isactrlsub c\isactrlsub t\isactrlsub {\isacharunderscore}{\kern0pt}\isactrlsub B\isactrlsub r\isactrlsub a\isactrlsub k\isactrlsub e\isactrlsub C\isactrlsub o\isactrlsub m\isactrlsub p\isactrlsub o\isactrlsub n\isactrlsub e\isactrlsub n\isactrlsub t{\isacharbrackleft}{\kern0pt}code{\isacharunderscore}{\kern0pt}unfold{\isacharbrackright}{\kern0pt}{\isacharcolon}{\kern0pt}\isanewline}%
\SNIP{definition:StrictRefEqObject-BrakeComponent-1}{%
\ \ \ \ {\isachardoublequoteopen}{\isacharparenleft}{\kern0pt}x{\isacharcolon}{\kern0pt}{\isacharcolon}{\kern0pt}BrakeComponent{\isacharparenright}{\kern0pt}\ {\isasymdoteq}\ y\ {\isasymequiv}\ StrictRefEq\isactrlsub O\isactrlsub b\isactrlsub j\isactrlsub e\isactrlsub c\isactrlsub t\ x\ y{\isachardoublequoteclose}}%
\SNIP{end:8dea1c-0}{%
\setisabellecontext{Brake{\isacharunderscore}{\kern0pt}System}%
\isakeywordTWO{end}\isamarkupfalse%
}%
\SNIP{overloading:StrictRefEq-0}{%
\setisabellecontext{Brake{\isacharunderscore}{\kern0pt}System}%
\isakeywordONE{overloading}\isamarkupfalse%
\ StrictRefEq\ {\isasymequiv}\ {\isachardoublequoteopen}StrictRefEq\ {\isacharcolon}{\kern0pt}{\isacharcolon}{\kern0pt}\ {\isacharbrackleft}{\kern0pt}ABSSensor{\isacharcomma}{\kern0pt}\ ABSSensor{\isacharbrackright}{\kern0pt}\ {\isasymRightarrow}\ Boolean{\isachardoublequoteclose}\isanewline}%
\SNIP{overloading:StrictRefEq-1}{%
\isakeywordTWO{begin}}%
\SNIP{definition:StrictRefEqObject-ABSSensor-0}{%
\setisabellecontext{Brake{\isacharunderscore}{\kern0pt}System}%
\isakeywordONE{definition}\isamarkupfalse%
\ StrictRefEq\isactrlsub O\isactrlsub b\isactrlsub j\isactrlsub e\isactrlsub c\isactrlsub t\isactrlsub {\isacharunderscore}{\kern0pt}\isactrlsub A\isactrlsub B\isactrlsub S\isactrlsub S\isactrlsub e\isactrlsub n\isactrlsub s\isactrlsub o\isactrlsub r{\isacharbrackleft}{\kern0pt}code{\isacharunderscore}{\kern0pt}unfold{\isacharbrackright}{\kern0pt}{\isacharcolon}{\kern0pt}\isanewline}%
\SNIP{definition:StrictRefEqObject-ABSSensor-1}{%
\ \ \ \ {\isachardoublequoteopen}{\isacharparenleft}{\kern0pt}x{\isacharcolon}{\kern0pt}{\isacharcolon}{\kern0pt}ABSSensor{\isacharparenright}{\kern0pt}\ {\isasymdoteq}\ y\ {\isasymequiv}\ StrictRefEq\isactrlsub O\isactrlsub b\isactrlsub j\isactrlsub e\isactrlsub c\isactrlsub t\ x\ y{\isachardoublequoteclose}}%
\SNIP{end:8dea1c-0}{%
\setisabellecontext{Brake{\isacharunderscore}{\kern0pt}System}%
\isakeywordTWO{end}\isamarkupfalse%
}%
\SNIP{overloading:StrictRefEq-0}{%
\setisabellecontext{Brake{\isacharunderscore}{\kern0pt}System}%
\isakeywordONE{overloading}\isamarkupfalse%
\ StrictRefEq\ {\isasymequiv}\ {\isachardoublequoteopen}StrictRefEq\ {\isacharcolon}{\kern0pt}{\isacharcolon}{\kern0pt}\ {\isacharbrackleft}{\kern0pt}BrakeCaliper{\isacharcomma}{\kern0pt}\ BrakeCaliper{\isacharbrackright}{\kern0pt}\ {\isasymRightarrow}\ Boolean{\isachardoublequoteclose}\isanewline}%
\SNIP{overloading:StrictRefEq-1}{%
\isakeywordTWO{begin}}%
\SNIP{definition:StrictRefEqObject-BrakeCaliper-0}{%
\setisabellecontext{Brake{\isacharunderscore}{\kern0pt}System}%
\isakeywordONE{definition}\isamarkupfalse%
\ StrictRefEq\isactrlsub O\isactrlsub b\isactrlsub j\isactrlsub e\isactrlsub c\isactrlsub t\isactrlsub {\isacharunderscore}{\kern0pt}\isactrlsub B\isactrlsub r\isactrlsub a\isactrlsub k\isactrlsub e\isactrlsub C\isactrlsub a\isactrlsub l\isactrlsub i\isactrlsub p\isactrlsub e\isactrlsub r{\isacharbrackleft}{\kern0pt}code{\isacharunderscore}{\kern0pt}unfold{\isacharbrackright}{\kern0pt}{\isacharcolon}{\kern0pt}\isanewline}%
\SNIP{definition:StrictRefEqObject-BrakeCaliper-1}{%
\ \ \ \ {\isachardoublequoteopen}{\isacharparenleft}{\kern0pt}x{\isacharcolon}{\kern0pt}{\isacharcolon}{\kern0pt}BrakeCaliper{\isacharparenright}{\kern0pt}\ {\isasymdoteq}\ y\ {\isasymequiv}\ StrictRefEq\isactrlsub O\isactrlsub b\isactrlsub j\isactrlsub e\isactrlsub c\isactrlsub t\ x\ y{\isachardoublequoteclose}}%
\SNIP{end:8dea1c-0}{%
\setisabellecontext{Brake{\isacharunderscore}{\kern0pt}System}%
\isakeywordTWO{end}\isamarkupfalse%
}%
\SNIP{overloading:StrictRefEq-0}{%
\setisabellecontext{Brake{\isacharunderscore}{\kern0pt}System}%
\isakeywordONE{overloading}\isamarkupfalse%
\ StrictRefEq\ {\isasymequiv}\ {\isachardoublequoteopen}StrictRefEq\ {\isacharcolon}{\kern0pt}{\isacharcolon}{\kern0pt}\ {\isacharbrackleft}{\kern0pt}BrakeHose{\isacharcomma}{\kern0pt}\ BrakeHose{\isacharbrackright}{\kern0pt}\ {\isasymRightarrow}\ Boolean{\isachardoublequoteclose}\isanewline}%
\SNIP{overloading:StrictRefEq-1}{%
\isakeywordTWO{begin}}%
\SNIP{definition:StrictRefEqObject-BrakeHose-0}{%
\setisabellecontext{Brake{\isacharunderscore}{\kern0pt}System}%
\isakeywordONE{definition}\isamarkupfalse%
\ StrictRefEq\isactrlsub O\isactrlsub b\isactrlsub j\isactrlsub e\isactrlsub c\isactrlsub t\isactrlsub {\isacharunderscore}{\kern0pt}\isactrlsub B\isactrlsub r\isactrlsub a\isactrlsub k\isactrlsub e\isactrlsub H\isactrlsub o\isactrlsub s\isactrlsub e{\isacharbrackleft}{\kern0pt}code{\isacharunderscore}{\kern0pt}unfold{\isacharbrackright}{\kern0pt}{\isacharcolon}{\kern0pt}\isanewline}%
\SNIP{definition:StrictRefEqObject-BrakeHose-1}{%
\ \ \ \ {\isachardoublequoteopen}{\isacharparenleft}{\kern0pt}x{\isacharcolon}{\kern0pt}{\isacharcolon}{\kern0pt}BrakeHose{\isacharparenright}{\kern0pt}\ {\isasymdoteq}\ y\ {\isasymequiv}\ StrictRefEq\isactrlsub O\isactrlsub b\isactrlsub j\isactrlsub e\isactrlsub c\isactrlsub t\ x\ y{\isachardoublequoteclose}}%
\SNIP{end:8dea1c-0}{%
\setisabellecontext{Brake{\isacharunderscore}{\kern0pt}System}%
\isakeywordTWO{end}\isamarkupfalse%
}%
\SNIP{overloading:StrictRefEq-0}{%
\setisabellecontext{Brake{\isacharunderscore}{\kern0pt}System}%
\isakeywordONE{overloading}\isamarkupfalse%
\ StrictRefEq\ {\isasymequiv}\ {\isachardoublequoteopen}StrictRefEq\ {\isacharcolon}{\kern0pt}{\isacharcolon}{\kern0pt}\ {\isacharbrackleft}{\kern0pt}BrakeDisk{\isacharcomma}{\kern0pt}\ BrakeDisk{\isacharbrackright}{\kern0pt}\ {\isasymRightarrow}\ Boolean{\isachardoublequoteclose}\isanewline}%
\SNIP{overloading:StrictRefEq-1}{%
\isakeywordTWO{begin}}%
\SNIP{definition:StrictRefEqObject-BrakeDisk-0}{%
\setisabellecontext{Brake{\isacharunderscore}{\kern0pt}System}%
\isakeywordONE{definition}\isamarkupfalse%
\ StrictRefEq\isactrlsub O\isactrlsub b\isactrlsub j\isactrlsub e\isactrlsub c\isactrlsub t\isactrlsub {\isacharunderscore}{\kern0pt}\isactrlsub B\isactrlsub r\isactrlsub a\isactrlsub k\isactrlsub e\isactrlsub D\isactrlsub i\isactrlsub s\isactrlsub k{\isacharbrackleft}{\kern0pt}code{\isacharunderscore}{\kern0pt}unfold{\isacharbrackright}{\kern0pt}{\isacharcolon}{\kern0pt}\isanewline}%
\SNIP{definition:StrictRefEqObject-BrakeDisk-1}{%
\ \ \ \ {\isachardoublequoteopen}{\isacharparenleft}{\kern0pt}x{\isacharcolon}{\kern0pt}{\isacharcolon}{\kern0pt}BrakeDisk{\isacharparenright}{\kern0pt}\ {\isasymdoteq}\ y\ {\isasymequiv}\ StrictRefEq\isactrlsub O\isactrlsub b\isactrlsub j\isactrlsub e\isactrlsub c\isactrlsub t\ x\ y{\isachardoublequoteclose}}%
\SNIP{end:8dea1c-0}{%
\setisabellecontext{Brake{\isacharunderscore}{\kern0pt}System}%
\isakeywordTWO{end}\isamarkupfalse%
}%
\SNIP{overloading:StrictRefEq-0}{%
\setisabellecontext{Brake{\isacharunderscore}{\kern0pt}System}%
\isakeywordONE{overloading}\isamarkupfalse%
\ StrictRefEq\ {\isasymequiv}\ {\isachardoublequoteopen}StrictRefEq\ {\isacharcolon}{\kern0pt}{\isacharcolon}{\kern0pt}\ {\isacharbrackleft}{\kern0pt}BrakePad{\isacharcomma}{\kern0pt}\ BrakePad{\isacharbrackright}{\kern0pt}\ {\isasymRightarrow}\ Boolean{\isachardoublequoteclose}\isanewline}%
\SNIP{overloading:StrictRefEq-1}{%
\isakeywordTWO{begin}}%
\SNIP{definition:StrictRefEqObject-BrakePad-0}{%
\setisabellecontext{Brake{\isacharunderscore}{\kern0pt}System}%
\isakeywordONE{definition}\isamarkupfalse%
\ StrictRefEq\isactrlsub O\isactrlsub b\isactrlsub j\isactrlsub e\isactrlsub c\isactrlsub t\isactrlsub {\isacharunderscore}{\kern0pt}\isactrlsub B\isactrlsub r\isactrlsub a\isactrlsub k\isactrlsub e\isactrlsub P\isactrlsub a\isactrlsub d{\isacharbrackleft}{\kern0pt}code{\isacharunderscore}{\kern0pt}unfold{\isacharbrackright}{\kern0pt}{\isacharcolon}{\kern0pt}\isanewline}%
\SNIP{definition:StrictRefEqObject-BrakePad-1}{%
\ \ \ \ {\isachardoublequoteopen}{\isacharparenleft}{\kern0pt}x{\isacharcolon}{\kern0pt}{\isacharcolon}{\kern0pt}BrakePad{\isacharparenright}{\kern0pt}\ {\isasymdoteq}\ y\ {\isasymequiv}\ StrictRefEq\isactrlsub O\isactrlsub b\isactrlsub j\isactrlsub e\isactrlsub c\isactrlsub t\ x\ y{\isachardoublequoteclose}}%
\SNIP{end:8dea1c-0}{%
\setisabellecontext{Brake{\isacharunderscore}{\kern0pt}System}%
\isakeywordTWO{end}\isamarkupfalse%
}%
\SNIP{overloading:StrictRefEq-0}{%
\setisabellecontext{Brake{\isacharunderscore}{\kern0pt}System}%
\isakeywordONE{overloading}\isamarkupfalse%
\ StrictRefEq\ {\isasymequiv}\ {\isachardoublequoteopen}StrictRefEq\ {\isacharcolon}{\kern0pt}{\isacharcolon}{\kern0pt}\ {\isacharbrackleft}{\kern0pt}CAD{\isacharunderscore}{\kern0pt}Model{\isacharcomma}{\kern0pt}\ CAD{\isacharunderscore}{\kern0pt}Model{\isacharbrackright}{\kern0pt}\ {\isasymRightarrow}\ Boolean{\isachardoublequoteclose}\isanewline}%
\SNIP{overloading:StrictRefEq-1}{%
\isakeywordTWO{begin}}%
\SNIP{definition:StrictRefEqObject-CAD-Model-0}{%
\setisabellecontext{Brake{\isacharunderscore}{\kern0pt}System}%
\isakeywordONE{definition}\isamarkupfalse%
\ StrictRefEq\isactrlsub O\isactrlsub b\isactrlsub j\isactrlsub e\isactrlsub c\isactrlsub t\isactrlsub {\isacharunderscore}{\kern0pt}\isactrlsub C\isactrlsub A\isactrlsub D\isactrlsub {\isacharunderscore}{\kern0pt}\isactrlsub M\isactrlsub o\isactrlsub d\isactrlsub e\isactrlsub l{\isacharbrackleft}{\kern0pt}code{\isacharunderscore}{\kern0pt}unfold{\isacharbrackright}{\kern0pt}{\isacharcolon}{\kern0pt}\isanewline}%
\SNIP{definition:StrictRefEqObject-CAD-Model-1}{%
\ \ \ \ {\isachardoublequoteopen}{\isacharparenleft}{\kern0pt}x{\isacharcolon}{\kern0pt}{\isacharcolon}{\kern0pt}CAD{\isacharunderscore}{\kern0pt}Model{\isacharparenright}{\kern0pt}\ {\isasymdoteq}\ y\ {\isasymequiv}\ StrictRefEq\isactrlsub O\isactrlsub b\isactrlsub j\isactrlsub e\isactrlsub c\isactrlsub t\ x\ y{\isachardoublequoteclose}}%
\SNIP{end:8dea1c-0}{%
\setisabellecontext{Brake{\isacharunderscore}{\kern0pt}System}%
\isakeywordTWO{end}\isamarkupfalse%
}%
\SNIP{overloading:StrictRefEq-0}{%
\setisabellecontext{Brake{\isacharunderscore}{\kern0pt}System}%
\isakeywordONE{overloading}\isamarkupfalse%
\ StrictRefEq\ {\isasymequiv}\ {\isachardoublequoteopen}StrictRefEq\ {\isacharcolon}{\kern0pt}{\isacharcolon}{\kern0pt}\ {\isacharbrackleft}{\kern0pt}Namespace{\isacharcomma}{\kern0pt}\ Namespace{\isacharbrackright}{\kern0pt}\ {\isasymRightarrow}\ Boolean{\isachardoublequoteclose}\isanewline}%
\SNIP{overloading:StrictRefEq-1}{%
\isakeywordTWO{begin}}%
\SNIP{definition:StrictRefEqObject-Namespace-0}{%
\setisabellecontext{Brake{\isacharunderscore}{\kern0pt}System}%
\isakeywordONE{definition}\isamarkupfalse%
\ StrictRefEq\isactrlsub O\isactrlsub b\isactrlsub j\isactrlsub e\isactrlsub c\isactrlsub t\isactrlsub {\isacharunderscore}{\kern0pt}\isactrlsub N\isactrlsub a\isactrlsub m\isactrlsub e\isactrlsub s\isactrlsub p\isactrlsub a\isactrlsub c\isactrlsub e{\isacharbrackleft}{\kern0pt}code{\isacharunderscore}{\kern0pt}unfold{\isacharbrackright}{\kern0pt}{\isacharcolon}{\kern0pt}\isanewline}%
\SNIP{definition:StrictRefEqObject-Namespace-1}{%
\ \ \ \ {\isachardoublequoteopen}{\isacharparenleft}{\kern0pt}x{\isacharcolon}{\kern0pt}{\isacharcolon}{\kern0pt}Namespace{\isacharparenright}{\kern0pt}\ {\isasymdoteq}\ y\ {\isasymequiv}\ StrictRefEq\isactrlsub O\isactrlsub b\isactrlsub j\isactrlsub e\isactrlsub c\isactrlsub t\ x\ y{\isachardoublequoteclose}}%
\SNIP{end:8dea1c-0}{%
\setisabellecontext{Brake{\isacharunderscore}{\kern0pt}System}%
\isakeywordTWO{end}\isamarkupfalse%
}%
\SNIP{overloading:StrictRefEq-0}{%
\setisabellecontext{Brake{\isacharunderscore}{\kern0pt}System}%
\isakeywordONE{overloading}\isamarkupfalse%
\ StrictRefEq\ {\isasymequiv}\ {\isachardoublequoteopen}StrictRefEq\ {\isacharcolon}{\kern0pt}{\isacharcolon}{\kern0pt}\ {\isacharbrackleft}{\kern0pt}Parameter{\isacharcomma}{\kern0pt}\ Parameter{\isacharbrackright}{\kern0pt}\ {\isasymRightarrow}\ Boolean{\isachardoublequoteclose}\isanewline}%
\SNIP{overloading:StrictRefEq-1}{%
\isakeywordTWO{begin}}%
\SNIP{definition:StrictRefEqObject-Parameter-0}{%
\setisabellecontext{Brake{\isacharunderscore}{\kern0pt}System}%
\isakeywordONE{definition}\isamarkupfalse%
\ StrictRefEq\isactrlsub O\isactrlsub b\isactrlsub j\isactrlsub e\isactrlsub c\isactrlsub t\isactrlsub {\isacharunderscore}{\kern0pt}\isactrlsub P\isactrlsub a\isactrlsub r\isactrlsub a\isactrlsub m\isactrlsub e\isactrlsub t\isactrlsub e\isactrlsub r{\isacharbrackleft}{\kern0pt}code{\isacharunderscore}{\kern0pt}unfold{\isacharbrackright}{\kern0pt}{\isacharcolon}{\kern0pt}\isanewline}%
\SNIP{definition:StrictRefEqObject-Parameter-1}{%
\ \ \ \ {\isachardoublequoteopen}{\isacharparenleft}{\kern0pt}x{\isacharcolon}{\kern0pt}{\isacharcolon}{\kern0pt}Parameter{\isacharparenright}{\kern0pt}\ {\isasymdoteq}\ y\ {\isasymequiv}\ StrictRefEq\isactrlsub O\isactrlsub b\isactrlsub j\isactrlsub e\isactrlsub c\isactrlsub t\ x\ y{\isachardoublequoteclose}}%
\SNIP{end:8dea1c-0}{%
\setisabellecontext{Brake{\isacharunderscore}{\kern0pt}System}%
\isakeywordTWO{end}\isamarkupfalse%
}%
\SNIP{overloading:StrictRefEq-0}{%
\setisabellecontext{Brake{\isacharunderscore}{\kern0pt}System}%
\isakeywordONE{overloading}\isamarkupfalse%
\ StrictRefEq\ {\isasymequiv}\ {\isachardoublequoteopen}StrictRefEq\ {\isacharcolon}{\kern0pt}{\isacharcolon}{\kern0pt}\isanewline}%
\SNIP{overloading:StrictRefEq-1}{%
\ \ {\isacharbrackleft}{\kern0pt}NumericParameter{\isacharcomma}{\kern0pt}\ NumericParameter{\isacharbrackright}{\kern0pt}\ {\isasymRightarrow}\ Boolean{\isachardoublequoteclose}\isanewline}%
\SNIP{overloading:StrictRefEq-2}{%
\isakeywordTWO{begin}}%
\SNIP{definition:StrictRefEqObject-NumericParameter-0}{%
\setisabellecontext{Brake{\isacharunderscore}{\kern0pt}System}%
\isakeywordONE{definition}\isamarkupfalse%
\ StrictRefEq\isactrlsub O\isactrlsub b\isactrlsub j\isactrlsub e\isactrlsub c\isactrlsub t\isactrlsub {\isacharunderscore}{\kern0pt}\isactrlsub N\isactrlsub u\isactrlsub m\isactrlsub e\isactrlsub r\isactrlsub i\isactrlsub c\isactrlsub P\isactrlsub a\isactrlsub r\isactrlsub a\isactrlsub m\isactrlsub e\isactrlsub t\isactrlsub e\isactrlsub r{\isacharbrackleft}{\kern0pt}code{\isacharunderscore}{\kern0pt}unfold{\isacharbrackright}{\kern0pt}{\isacharcolon}{\kern0pt}\isanewline}%
\SNIP{definition:StrictRefEqObject-NumericParameter-1}{%
\ \ \ \ {\isachardoublequoteopen}{\isacharparenleft}{\kern0pt}x{\isacharcolon}{\kern0pt}{\isacharcolon}{\kern0pt}NumericParameter{\isacharparenright}{\kern0pt}\ {\isasymdoteq}\ y\ {\isasymequiv}\ StrictRefEq\isactrlsub O\isactrlsub b\isactrlsub j\isactrlsub e\isactrlsub c\isactrlsub t\ x\ y{\isachardoublequoteclose}}%
\SNIP{end:8dea1c-0}{%
\setisabellecontext{Brake{\isacharunderscore}{\kern0pt}System}%
\isakeywordTWO{end}\isamarkupfalse%
}%
\SNIP{overloading:StrictRefEq-0}{%
\setisabellecontext{Brake{\isacharunderscore}{\kern0pt}System}%
\isakeywordONE{overloading}\isamarkupfalse%
\ StrictRefEq\ {\isasymequiv}\ {\isachardoublequoteopen}StrictRefEq\ {\isacharcolon}{\kern0pt}{\isacharcolon}{\kern0pt}\isanewline}%
\SNIP{overloading:StrictRefEq-1}{%
\ \ {\isacharbrackleft}{\kern0pt}StringParameter{\isacharcomma}{\kern0pt}\ StringParameter{\isacharbrackright}{\kern0pt}\ {\isasymRightarrow}\ Boolean{\isachardoublequoteclose}\isanewline}%
\SNIP{overloading:StrictRefEq-2}{%
\isakeywordTWO{begin}}%
\SNIP{definition:StrictRefEqObject-StringParameter-0}{%
\setisabellecontext{Brake{\isacharunderscore}{\kern0pt}System}%
\isakeywordONE{definition}\isamarkupfalse%
\ StrictRefEq\isactrlsub O\isactrlsub b\isactrlsub j\isactrlsub e\isactrlsub c\isactrlsub t\isactrlsub {\isacharunderscore}{\kern0pt}\isactrlsub S\isactrlsub t\isactrlsub r\isactrlsub i\isactrlsub n\isactrlsub g\isactrlsub P\isactrlsub a\isactrlsub r\isactrlsub a\isactrlsub m\isactrlsub e\isactrlsub t\isactrlsub e\isactrlsub r{\isacharbrackleft}{\kern0pt}code{\isacharunderscore}{\kern0pt}unfold{\isacharbrackright}{\kern0pt}{\isacharcolon}{\kern0pt}\isanewline}%
\SNIP{definition:StrictRefEqObject-StringParameter-1}{%
\ \ \ \ {\isachardoublequoteopen}{\isacharparenleft}{\kern0pt}x{\isacharcolon}{\kern0pt}{\isacharcolon}{\kern0pt}StringParameter{\isacharparenright}{\kern0pt}\ {\isasymdoteq}\ y\ {\isasymequiv}\ StrictRefEq\isactrlsub O\isactrlsub b\isactrlsub j\isactrlsub e\isactrlsub c\isactrlsub t\ x\ y{\isachardoublequoteclose}}%
\SNIP{end:8dea1c-0}{%
\setisabellecontext{Brake{\isacharunderscore}{\kern0pt}System}%
\isakeywordTWO{end}\isamarkupfalse%
}%
\SNIP{overloading:StrictRefEq-0}{%
\setisabellecontext{Brake{\isacharunderscore}{\kern0pt}System}%
\isakeywordONE{overloading}\isamarkupfalse%
\ StrictRefEq\ {\isasymequiv}\ {\isachardoublequoteopen}StrictRefEq\ {\isacharcolon}{\kern0pt}{\isacharcolon}{\kern0pt}\isanewline}%
\SNIP{overloading:StrictRefEq-1}{%
\ \ {\isacharbrackleft}{\kern0pt}BooleanParameter{\isacharcomma}{\kern0pt}\ BooleanParameter{\isacharbrackright}{\kern0pt}\ {\isasymRightarrow}\ Boolean{\isachardoublequoteclose}\isanewline}%
\SNIP{overloading:StrictRefEq-2}{%
\isakeywordTWO{begin}}%
\SNIP{definition:StrictRefEqObject-BooleanParameter-0}{%
\setisabellecontext{Brake{\isacharunderscore}{\kern0pt}System}%
\isakeywordONE{definition}\isamarkupfalse%
\ StrictRefEq\isactrlsub O\isactrlsub b\isactrlsub j\isactrlsub e\isactrlsub c\isactrlsub t\isactrlsub {\isacharunderscore}{\kern0pt}\isactrlsub B\isactrlsub o\isactrlsub o\isactrlsub l\isactrlsub e\isactrlsub a\isactrlsub n\isactrlsub P\isactrlsub a\isactrlsub r\isactrlsub a\isactrlsub m\isactrlsub e\isactrlsub t\isactrlsub e\isactrlsub r{\isacharbrackleft}{\kern0pt}code{\isacharunderscore}{\kern0pt}unfold{\isacharbrackright}{\kern0pt}{\isacharcolon}{\kern0pt}\isanewline}%
\SNIP{definition:StrictRefEqObject-BooleanParameter-1}{%
\ \ \ \ {\isachardoublequoteopen}{\isacharparenleft}{\kern0pt}x{\isacharcolon}{\kern0pt}{\isacharcolon}{\kern0pt}BooleanParameter{\isacharparenright}{\kern0pt}\ {\isasymdoteq}\ y\ {\isasymequiv}\ StrictRefEq\isactrlsub O\isactrlsub b\isactrlsub j\isactrlsub e\isactrlsub c\isactrlsub t\ x\ y{\isachardoublequoteclose}}%
\SNIP{end:8dea1c-0}{%
\setisabellecontext{Brake{\isacharunderscore}{\kern0pt}System}%
\isakeywordTWO{end}\isamarkupfalse%
}%
\SNIP{lemmas:cps23-0}{%
\setisabellecontext{Brake{\isacharunderscore}{\kern0pt}System}%
\isakeywordONE{lemmas}\isamarkupfalse%
\ cps{\isadigit{2}}{\isadigit{3}}\ {\isacharequal}{\kern0pt}\isanewline}%
\SNIP{lemmas:cps23-1}{%
\ \ \ \ cp{\isacharunderscore}{\kern0pt}StrictRefEq\isactrlsub O\isactrlsub b\isactrlsub j\isactrlsub e\isactrlsub c\isactrlsub t{\isacharbrackleft}{\kern0pt}of\ {\isachardoublequoteopen}x{\isacharcolon}{\kern0pt}{\isacharcolon}{\kern0pt}BrakeSystem{\isachardoublequoteclose}\ {\isachardoublequoteopen}y{\isacharcolon}{\kern0pt}{\isacharcolon}{\kern0pt}BrakeSystem{\isachardoublequoteclose}\ {\isachardoublequoteopen}{\isasymtau}{\isacharcolon}{\kern0pt}{\isacharcolon}{\kern0pt}{\isasymAA}\ st{\isachardoublequoteclose}{\isacharcomma}{\kern0pt}\isanewline}%
\SNIP{lemmas:cps23-2}{%
\ \ \ \ \ \ \ \ \ \ \ \ \ \ \ \ \ \ \ \ simplified\ StrictRefEq\isactrlsub O\isactrlsub b\isactrlsub j\isactrlsub e\isactrlsub c\isactrlsub t\isactrlsub {\isacharunderscore}{\kern0pt}\isactrlsub B\isactrlsub r\isactrlsub a\isactrlsub k\isactrlsub e\isactrlsub S\isactrlsub y\isactrlsub s\isactrlsub t\isactrlsub e\isactrlsub m{\isacharbrackleft}{\kern0pt}symmetric{\isacharbrackright}{\kern0pt}{\isacharbrackright}{\kern0pt}\isanewline}%
\SNIP{lemmas:cps23-3}{%
\ \ \ \ cp{\isacharunderscore}{\kern0pt}intro{\isacharparenleft}{\kern0pt}{\isadigit{9}}{\isacharparenright}{\kern0pt}\ \ \ \ \ \ {\isacharbrackleft}{\kern0pt}of\ {\isachardoublequoteopen}C{\isacharcolon}{\kern0pt}{\isacharcolon}{\kern0pt}BrakeSystem\ {\isasymRightarrow}\ BrakeSystem{\isachardoublequoteclose}\isanewline}%
\SNIP{lemmas:cps23-4}{%
\ \ \ \ \ \ \ \ \ \ \ \ \ \ \ \ \ \ \ \ \ \ \ \ \ \ {\isachardoublequoteopen}D{\isacharcolon}{\kern0pt}{\isacharcolon}{\kern0pt}BrakeSystem\ {\isasymRightarrow}\ BrakeSystem{\isachardoublequoteclose}{\isacharcomma}{\kern0pt}\isanewline}%
\SNIP{lemmas:cps23-5}{%
\ \ \ \ \ \ \ \ \ \ \ \ \ \ \ \ \ \ \ \ simplified\ StrictRefEq\isactrlsub O\isactrlsub b\isactrlsub j\isactrlsub e\isactrlsub c\isactrlsub t\isactrlsub {\isacharunderscore}{\kern0pt}\isactrlsub B\isactrlsub r\isactrlsub a\isactrlsub k\isactrlsub e\isactrlsub S\isactrlsub y\isactrlsub s\isactrlsub t\isactrlsub e\isactrlsub m{\isacharbrackleft}{\kern0pt}symmetric{\isacharbrackright}{\kern0pt}\ {\isacharbrackright}{\kern0pt}\isanewline}%
\SNIP{lemmas:cps23-6}{%
\ \ \ \ StrictRefEq\isactrlsub O\isactrlsub b\isactrlsub j\isactrlsub e\isactrlsub c\isactrlsub t{\isacharunderscore}{\kern0pt}def\ \ \ \ \ {\isacharbrackleft}{\kern0pt}of\ {\isachardoublequoteopen}x{\isacharcolon}{\kern0pt}{\isacharcolon}{\kern0pt}BrakeSystem{\isachardoublequoteclose}\ {\isachardoublequoteopen}y{\isacharcolon}{\kern0pt}{\isacharcolon}{\kern0pt}BrakeSystem{\isachardoublequoteclose}{\isacharcomma}{\kern0pt}\isanewline}%
\SNIP{lemmas:cps23-7}{%
\ \ \ \ \ \ \ \ \ \ \ \ \ \ \ \ \ \ \ \ simplified\ StrictRefEq\isactrlsub O\isactrlsub b\isactrlsub j\isactrlsub e\isactrlsub c\isactrlsub t\isactrlsub {\isacharunderscore}{\kern0pt}\isactrlsub B\isactrlsub r\isactrlsub a\isactrlsub k\isactrlsub e\isactrlsub S\isactrlsub y\isactrlsub s\isactrlsub t\isactrlsub e\isactrlsub m{\isacharbrackleft}{\kern0pt}symmetric{\isacharbrackright}{\kern0pt}{\isacharbrackright}{\kern0pt}\isanewline}%
\SNIP{lemmas:cps23-8}{%
\ \ \ \ StrictRefEq\isactrlsub O\isactrlsub b\isactrlsub j\isactrlsub e\isactrlsub c\isactrlsub t{\isacharunderscore}{\kern0pt}defargs\ {\isacharbrackleft}{\kern0pt}of\ {\isacharunderscore}{\kern0pt}\ {\isachardoublequoteopen}x{\isacharcolon}{\kern0pt}{\isacharcolon}{\kern0pt}BrakeSystem{\isachardoublequoteclose}\ {\isachardoublequoteopen}y{\isacharcolon}{\kern0pt}{\isacharcolon}{\kern0pt}BrakeSystem{\isachardoublequoteclose}{\isacharcomma}{\kern0pt}\isanewline}%
\SNIP{lemmas:cps23-9}{%
\ \ \ \ \ \ \ \ \ \ \ \ \ \ \ \ \ \ \ \ simplified\ StrictRefEq\isactrlsub O\isactrlsub b\isactrlsub j\isactrlsub e\isactrlsub c\isactrlsub t\isactrlsub {\isacharunderscore}{\kern0pt}\isactrlsub B\isactrlsub r\isactrlsub a\isactrlsub k\isactrlsub e\isactrlsub S\isactrlsub y\isactrlsub s\isactrlsub t\isactrlsub e\isactrlsub m{\isacharbrackleft}{\kern0pt}symmetric{\isacharbrackright}{\kern0pt}{\isacharbrackright}{\kern0pt}\isanewline}%
\SNIP{lemmas:cps23-10}{%
\ \ \ \ StrictRefEq\isactrlsub O\isactrlsub b\isactrlsub j\isactrlsub e\isactrlsub c\isactrlsub t{\isacharunderscore}{\kern0pt}strict{\isadigit{1}}\ {\isacharbrackleft}{\kern0pt}of\ {\isachardoublequoteopen}x{\isacharcolon}{\kern0pt}{\isacharcolon}{\kern0pt}BrakeSystem{\isachardoublequoteclose}{\isacharcomma}{\kern0pt}\isanewline}%
\SNIP{lemmas:cps23-11}{%
\ \ \ \ \ \ \ \ \ \ \ \ \ \ \ \ \ \ \ \ simplified\ StrictRefEq\isactrlsub O\isactrlsub b\isactrlsub j\isactrlsub e\isactrlsub c\isactrlsub t\isactrlsub {\isacharunderscore}{\kern0pt}\isactrlsub B\isactrlsub r\isactrlsub a\isactrlsub k\isactrlsub e\isactrlsub S\isactrlsub y\isactrlsub s\isactrlsub t\isactrlsub e\isactrlsub m{\isacharbrackleft}{\kern0pt}symmetric{\isacharbrackright}{\kern0pt}{\isacharbrackright}{\kern0pt}\isanewline}%
\SNIP{lemmas:cps23-12}{%
\ \ \ \ StrictRefEq\isactrlsub O\isactrlsub b\isactrlsub j\isactrlsub e\isactrlsub c\isactrlsub t{\isacharunderscore}{\kern0pt}strict{\isadigit{2}}\ {\isacharbrackleft}{\kern0pt}of\ {\isachardoublequoteopen}x{\isacharcolon}{\kern0pt}{\isacharcolon}{\kern0pt}BrakeSystem{\isachardoublequoteclose}{\isacharcomma}{\kern0pt}\isanewline}%
\SNIP{lemmas:cps23-13}{%
\ \ \ \ \ \ \ \ \ \ \ \ \ \ \ \ \ \ \ \ simplified\ StrictRefEq\isactrlsub O\isactrlsub b\isactrlsub j\isactrlsub e\isactrlsub c\isactrlsub t\isactrlsub {\isacharunderscore}{\kern0pt}\isactrlsub B\isactrlsub r\isactrlsub a\isactrlsub k\isactrlsub e\isactrlsub S\isactrlsub y\isactrlsub s\isactrlsub t\isactrlsub e\isactrlsub m{\isacharbrackleft}{\kern0pt}symmetric{\isacharbrackright}{\kern0pt}{\isacharbrackright}{\kern0pt}\isanewline}%
\SNIP{lemmas:cps23-14}{%
\ \ \ \ cp{\isacharunderscore}{\kern0pt}StrictRefEq\isactrlsub O\isactrlsub b\isactrlsub j\isactrlsub e\isactrlsub c\isactrlsub t{\isacharbrackleft}{\kern0pt}of\ {\isachardoublequoteopen}x{\isacharcolon}{\kern0pt}{\isacharcolon}{\kern0pt}BrakeSystem{\isachardoublequoteclose}\ {\isachardoublequoteopen}y{\isacharcolon}{\kern0pt}{\isacharcolon}{\kern0pt}BrakeSystem{\isachardoublequoteclose}\ {\isachardoublequoteopen}{\isasymtau}{\isacharcolon}{\kern0pt}{\isacharcolon}{\kern0pt}{\isasymAA}\ st{\isachardoublequoteclose}{\isacharcomma}{\kern0pt}\isanewline}%
\SNIP{lemmas:cps23-15}{%
\ \ \ \ \ \ \ \ \ \ \ \ \ \ \ \ \ \ \ \ simplified\ StrictRefEq\isactrlsub O\isactrlsub b\isactrlsub j\isactrlsub e\isactrlsub c\isactrlsub t\isactrlsub {\isacharunderscore}{\kern0pt}\isactrlsub B\isactrlsub r\isactrlsub a\isactrlsub k\isactrlsub e\isactrlsub S\isactrlsub y\isactrlsub s\isactrlsub t\isactrlsub e\isactrlsub m{\isacharbrackleft}{\kern0pt}symmetric{\isacharbrackright}{\kern0pt}{\isacharbrackright}{\kern0pt}\isanewline}%
\SNIP{lemmas:cps23-16}{%
\ \ \ \ cp{\isacharunderscore}{\kern0pt}StrictRefEq\isactrlsub O\isactrlsub b\isactrlsub j\isactrlsub e\isactrlsub c\isactrlsub t{\isacharbrackleft}{\kern0pt}of\ {\isachardoublequoteopen}x{\isacharcolon}{\kern0pt}{\isacharcolon}{\kern0pt}BrakeComponent{\isachardoublequoteclose}\ {\isachardoublequoteopen}y{\isacharcolon}{\kern0pt}{\isacharcolon}{\kern0pt}BrakeComponent{\isachardoublequoteclose}\ {\isachardoublequoteopen}{\isasymtau}{\isacharcolon}{\kern0pt}{\isacharcolon}{\kern0pt}{\isasymAA}\ st{\isachardoublequoteclose}{\isacharcomma}{\kern0pt}\isanewline}%
\SNIP{lemmas:cps23-17}{%
\ \ \ \ \ \ \ \ \ \ \ \ \ \ \ \ \ \ \ \ simplified\ StrictRefEq\isactrlsub O\isactrlsub b\isactrlsub j\isactrlsub e\isactrlsub c\isactrlsub t\isactrlsub {\isacharunderscore}{\kern0pt}\isactrlsub B\isactrlsub r\isactrlsub a\isactrlsub k\isactrlsub e\isactrlsub C\isactrlsub o\isactrlsub m\isactrlsub p\isactrlsub o\isactrlsub n\isactrlsub e\isactrlsub n\isactrlsub t{\isacharbrackleft}{\kern0pt}symmetric{\isacharbrackright}{\kern0pt}{\isacharbrackright}{\kern0pt}\isanewline}%
\SNIP{lemmas:cps23-18}{%
\ \ \ \ cp{\isacharunderscore}{\kern0pt}intro{\isacharparenleft}{\kern0pt}{\isadigit{9}}{\isacharparenright}{\kern0pt}\ {\isacharbrackleft}{\kern0pt}of\ {\isachardoublequoteopen}C{\isacharcolon}{\kern0pt}{\isacharcolon}{\kern0pt}BrakeComponent\ {\isasymRightarrow}\ BrakeComponent{\isachardoublequoteclose}\isanewline}%
\SNIP{lemmas:cps23-19}{%
\ \ \ \ \ \ \ \ \ \ \ \ \ \ \ \ \ \ \ \ \ \ {\isachardoublequoteopen}D{\isacharcolon}{\kern0pt}{\isacharcolon}{\kern0pt}BrakeComponent\ {\isasymRightarrow}\ BrakeComponent{\isachardoublequoteclose}{\isacharcomma}{\kern0pt}\isanewline}%
\SNIP{lemmas:cps23-20}{%
\ \ \ \ \ \ \ \ \ \ \ \ \ \ \ \ \ \ \ \ simplified\ StrictRefEq\isactrlsub O\isactrlsub b\isactrlsub j\isactrlsub e\isactrlsub c\isactrlsub t\isactrlsub {\isacharunderscore}{\kern0pt}\isactrlsub B\isactrlsub r\isactrlsub a\isactrlsub k\isactrlsub e\isactrlsub C\isactrlsub o\isactrlsub m\isactrlsub p\isactrlsub o\isactrlsub n\isactrlsub e\isactrlsub n\isactrlsub t{\isacharbrackleft}{\kern0pt}symmetric{\isacharbrackright}{\kern0pt}\ {\isacharbrackright}{\kern0pt}\isanewline}%
\SNIP{lemmas:cps23-21}{%
\ \ \ \ StrictRefEq\isactrlsub O\isactrlsub b\isactrlsub j\isactrlsub e\isactrlsub c\isactrlsub t{\isacharunderscore}{\kern0pt}def\ \ \ \ \ {\isacharbrackleft}{\kern0pt}of\ {\isachardoublequoteopen}x{\isacharcolon}{\kern0pt}{\isacharcolon}{\kern0pt}BrakeComponent{\isachardoublequoteclose}\ {\isachardoublequoteopen}y{\isacharcolon}{\kern0pt}{\isacharcolon}{\kern0pt}BrakeComponent{\isachardoublequoteclose}{\isacharcomma}{\kern0pt}\isanewline}%
\SNIP{lemmas:cps23-22}{%
\ \ \ \ \ \ \ \ \ \ \ \ \ \ \ \ \ \ \ \ simplified\ StrictRefEq\isactrlsub O\isactrlsub b\isactrlsub j\isactrlsub e\isactrlsub c\isactrlsub t\isactrlsub {\isacharunderscore}{\kern0pt}\isactrlsub B\isactrlsub r\isactrlsub a\isactrlsub k\isactrlsub e\isactrlsub C\isactrlsub o\isactrlsub m\isactrlsub p\isactrlsub o\isactrlsub n\isactrlsub e\isactrlsub n\isactrlsub t{\isacharbrackleft}{\kern0pt}symmetric{\isacharbrackright}{\kern0pt}{\isacharbrackright}{\kern0pt}\isanewline}%
\SNIP{lemmas:cps23-23}{%
\ \ \ \ StrictRefEq\isactrlsub O\isactrlsub b\isactrlsub j\isactrlsub e\isactrlsub c\isactrlsub t{\isacharunderscore}{\kern0pt}defargs\ {\isacharbrackleft}{\kern0pt}of\ {\isacharunderscore}{\kern0pt}\ {\isachardoublequoteopen}x{\isacharcolon}{\kern0pt}{\isacharcolon}{\kern0pt}BrakeComponent{\isachardoublequoteclose}\ {\isachardoublequoteopen}y{\isacharcolon}{\kern0pt}{\isacharcolon}{\kern0pt}BrakeComponent{\isachardoublequoteclose}{\isacharcomma}{\kern0pt}\isanewline}%
\SNIP{lemmas:cps23-24}{%
\ \ \ \ \ \ \ \ \ \ \ \ \ \ \ \ \ \ \ \ simplified\ StrictRefEq\isactrlsub O\isactrlsub b\isactrlsub j\isactrlsub e\isactrlsub c\isactrlsub t\isactrlsub {\isacharunderscore}{\kern0pt}\isactrlsub B\isactrlsub r\isactrlsub a\isactrlsub k\isactrlsub e\isactrlsub C\isactrlsub o\isactrlsub m\isactrlsub p\isactrlsub o\isactrlsub n\isactrlsub e\isactrlsub n\isactrlsub t{\isacharbrackleft}{\kern0pt}symmetric{\isacharbrackright}{\kern0pt}{\isacharbrackright}{\kern0pt}\isanewline}%
\SNIP{lemmas:cps23-25}{%
\ \ \ \ StrictRefEq\isactrlsub O\isactrlsub b\isactrlsub j\isactrlsub e\isactrlsub c\isactrlsub t{\isacharunderscore}{\kern0pt}strict{\isadigit{1}}\ {\isacharbrackleft}{\kern0pt}of\ {\isachardoublequoteopen}x{\isacharcolon}{\kern0pt}{\isacharcolon}{\kern0pt}BrakeComponent{\isachardoublequoteclose}{\isacharcomma}{\kern0pt}\isanewline}%
\SNIP{lemmas:cps23-26}{%
\ \ \ \ \ \ \ \ \ \ \ \ \ \ \ \ \ \ \ \ simplified\ StrictRefEq\isactrlsub O\isactrlsub b\isactrlsub j\isactrlsub e\isactrlsub c\isactrlsub t\isactrlsub {\isacharunderscore}{\kern0pt}\isactrlsub B\isactrlsub r\isactrlsub a\isactrlsub k\isactrlsub e\isactrlsub C\isactrlsub o\isactrlsub m\isactrlsub p\isactrlsub o\isactrlsub n\isactrlsub e\isactrlsub n\isactrlsub t{\isacharbrackleft}{\kern0pt}symmetric{\isacharbrackright}{\kern0pt}{\isacharbrackright}{\kern0pt}\isanewline}%
\SNIP{lemmas:cps23-27}{%
\ \ \ \ StrictRefEq\isactrlsub O\isactrlsub b\isactrlsub j\isactrlsub e\isactrlsub c\isactrlsub t{\isacharunderscore}{\kern0pt}strict{\isadigit{2}}\ {\isacharbrackleft}{\kern0pt}of\ {\isachardoublequoteopen}x{\isacharcolon}{\kern0pt}{\isacharcolon}{\kern0pt}BrakeComponent{\isachardoublequoteclose}{\isacharcomma}{\kern0pt}\isanewline}%
\SNIP{lemmas:cps23-28}{%
\ \ \ \ \ \ \ \ \ \ \ \ \ \ \ \ \ \ \ \ simplified\ StrictRefEq\isactrlsub O\isactrlsub b\isactrlsub j\isactrlsub e\isactrlsub c\isactrlsub t\isactrlsub {\isacharunderscore}{\kern0pt}\isactrlsub B\isactrlsub r\isactrlsub a\isactrlsub k\isactrlsub e\isactrlsub C\isactrlsub o\isactrlsub m\isactrlsub p\isactrlsub o\isactrlsub n\isactrlsub e\isactrlsub n\isactrlsub t{\isacharbrackleft}{\kern0pt}symmetric{\isacharbrackright}{\kern0pt}{\isacharbrackright}{\kern0pt}\isanewline}%
\SNIP{lemmas:cps23-29}{%
\ \ \ \ cp{\isacharunderscore}{\kern0pt}StrictRefEq\isactrlsub O\isactrlsub b\isactrlsub j\isactrlsub e\isactrlsub c\isactrlsub t{\isacharbrackleft}{\kern0pt}of\ {\isachardoublequoteopen}x{\isacharcolon}{\kern0pt}{\isacharcolon}{\kern0pt}BrakeComponent{\isachardoublequoteclose}\ {\isachardoublequoteopen}y{\isacharcolon}{\kern0pt}{\isacharcolon}{\kern0pt}BrakeComponent{\isachardoublequoteclose}\ {\isachardoublequoteopen}{\isasymtau}{\isacharcolon}{\kern0pt}{\isacharcolon}{\kern0pt}{\isasymAA}\ st{\isachardoublequoteclose}{\isacharcomma}{\kern0pt}\isanewline}%
\SNIP{lemmas:cps23-30}{%
\ \ \ \ \ \ \ \ \ \ \ \ \ \ \ \ \ \ \ \ simplified\ StrictRefEq\isactrlsub O\isactrlsub b\isactrlsub j\isactrlsub e\isactrlsub c\isactrlsub t\isactrlsub {\isacharunderscore}{\kern0pt}\isactrlsub B\isactrlsub r\isactrlsub a\isactrlsub k\isactrlsub e\isactrlsub C\isactrlsub o\isactrlsub m\isactrlsub p\isactrlsub o\isactrlsub n\isactrlsub e\isactrlsub n\isactrlsub t{\isacharbrackleft}{\kern0pt}symmetric{\isacharbrackright}{\kern0pt}{\isacharbrackright}{\kern0pt}\isanewline}%
\SNIP{lemmas:cps23-31}{%
\ \ \ \ cp{\isacharunderscore}{\kern0pt}StrictRefEq\isactrlsub O\isactrlsub b\isactrlsub j\isactrlsub e\isactrlsub c\isactrlsub t{\isacharbrackleft}{\kern0pt}of\ {\isachardoublequoteopen}x{\isacharcolon}{\kern0pt}{\isacharcolon}{\kern0pt}ABSSensor{\isachardoublequoteclose}\ {\isachardoublequoteopen}y{\isacharcolon}{\kern0pt}{\isacharcolon}{\kern0pt}ABSSensor{\isachardoublequoteclose}\ {\isachardoublequoteopen}{\isasymtau}{\isacharcolon}{\kern0pt}{\isacharcolon}{\kern0pt}{\isasymAA}\ st{\isachardoublequoteclose}{\isacharcomma}{\kern0pt}\isanewline}%
\SNIP{lemmas:cps23-32}{%
\ \ \ \ \ \ \ \ \ \ \ \ \ \ \ \ \ \ \ \ simplified\ StrictRefEq\isactrlsub O\isactrlsub b\isactrlsub j\isactrlsub e\isactrlsub c\isactrlsub t\isactrlsub {\isacharunderscore}{\kern0pt}\isactrlsub A\isactrlsub B\isactrlsub S\isactrlsub S\isactrlsub e\isactrlsub n\isactrlsub s\isactrlsub o\isactrlsub r{\isacharbrackleft}{\kern0pt}symmetric{\isacharbrackright}{\kern0pt}{\isacharbrackright}{\kern0pt}\isanewline}%
\SNIP{lemmas:cps23-33}{%
\ \ \ \ cp{\isacharunderscore}{\kern0pt}intro{\isacharparenleft}{\kern0pt}{\isadigit{9}}{\isacharparenright}{\kern0pt}\ {\isacharbrackleft}{\kern0pt}of\ {\isachardoublequoteopen}C{\isacharcolon}{\kern0pt}{\isacharcolon}{\kern0pt}ABSSensor\ {\isasymRightarrow}\ ABSSensor{\isachardoublequoteclose}\ {\isachardoublequoteopen}D{\isacharcolon}{\kern0pt}{\isacharcolon}{\kern0pt}ABSSensor\ {\isasymRightarrow}\ ABSSensor{\isachardoublequoteclose}{\isacharcomma}{\kern0pt}\isanewline}%
\SNIP{lemmas:cps23-34}{%
\ \ \ \ \ \ \ \ \ \ \ \ \ \ \ \ \ \ \ \ simplified\ StrictRefEq\isactrlsub O\isactrlsub b\isactrlsub j\isactrlsub e\isactrlsub c\isactrlsub t\isactrlsub {\isacharunderscore}{\kern0pt}\isactrlsub A\isactrlsub B\isactrlsub S\isactrlsub S\isactrlsub e\isactrlsub n\isactrlsub s\isactrlsub o\isactrlsub r{\isacharbrackleft}{\kern0pt}symmetric{\isacharbrackright}{\kern0pt}\ {\isacharbrackright}{\kern0pt}\isanewline}%
\SNIP{lemmas:cps23-35}{%
\ \ \ \ StrictRefEq\isactrlsub O\isactrlsub b\isactrlsub j\isactrlsub e\isactrlsub c\isactrlsub t{\isacharunderscore}{\kern0pt}def\ \ \ \ \ {\isacharbrackleft}{\kern0pt}of\ {\isachardoublequoteopen}x{\isacharcolon}{\kern0pt}{\isacharcolon}{\kern0pt}ABSSensor{\isachardoublequoteclose}\ {\isachardoublequoteopen}y{\isacharcolon}{\kern0pt}{\isacharcolon}{\kern0pt}ABSSensor{\isachardoublequoteclose}{\isacharcomma}{\kern0pt}\isanewline}%
\SNIP{lemmas:cps23-36}{%
\ \ \ \ \ \ \ \ \ \ \ \ \ \ \ \ \ \ \ \ simplified\ StrictRefEq\isactrlsub O\isactrlsub b\isactrlsub j\isactrlsub e\isactrlsub c\isactrlsub t\isactrlsub {\isacharunderscore}{\kern0pt}\isactrlsub A\isactrlsub B\isactrlsub S\isactrlsub S\isactrlsub e\isactrlsub n\isactrlsub s\isactrlsub o\isactrlsub r{\isacharbrackleft}{\kern0pt}symmetric{\isacharbrackright}{\kern0pt}{\isacharbrackright}{\kern0pt}\isanewline}%
\SNIP{lemmas:cps23-37}{%
\ \ \ \ StrictRefEq\isactrlsub O\isactrlsub b\isactrlsub j\isactrlsub e\isactrlsub c\isactrlsub t{\isacharunderscore}{\kern0pt}defargs\ {\isacharbrackleft}{\kern0pt}of\ {\isacharunderscore}{\kern0pt}\ {\isachardoublequoteopen}x{\isacharcolon}{\kern0pt}{\isacharcolon}{\kern0pt}ABSSensor{\isachardoublequoteclose}\ {\isachardoublequoteopen}y{\isacharcolon}{\kern0pt}{\isacharcolon}{\kern0pt}ABSSensor{\isachardoublequoteclose}{\isacharcomma}{\kern0pt}\isanewline}%
\SNIP{lemmas:cps23-38}{%
\ \ \ \ \ \ \ \ \ \ \ \ \ \ \ \ \ \ \ \ simplified\ StrictRefEq\isactrlsub O\isactrlsub b\isactrlsub j\isactrlsub e\isactrlsub c\isactrlsub t\isactrlsub {\isacharunderscore}{\kern0pt}\isactrlsub A\isactrlsub B\isactrlsub S\isactrlsub S\isactrlsub e\isactrlsub n\isactrlsub s\isactrlsub o\isactrlsub r{\isacharbrackleft}{\kern0pt}symmetric{\isacharbrackright}{\kern0pt}{\isacharbrackright}{\kern0pt}\isanewline}%
\SNIP{lemmas:cps23-39}{%
\ \ \ \ StrictRefEq\isactrlsub O\isactrlsub b\isactrlsub j\isactrlsub e\isactrlsub c\isactrlsub t{\isacharunderscore}{\kern0pt}strict{\isadigit{1}}\ {\isacharbrackleft}{\kern0pt}of\ {\isachardoublequoteopen}x{\isacharcolon}{\kern0pt}{\isacharcolon}{\kern0pt}ABSSensor{\isachardoublequoteclose}{\isacharcomma}{\kern0pt}\ simplified\ StrictRefEq\isactrlsub O\isactrlsub b\isactrlsub j\isactrlsub e\isactrlsub c\isactrlsub t\isactrlsub {\isacharunderscore}{\kern0pt}\isactrlsub A\isactrlsub B\isactrlsub S\isactrlsub S\isactrlsub e\isactrlsub n\isactrlsub s\isactrlsub o\isactrlsub r{\isacharbrackleft}{\kern0pt}symmetric{\isacharbrackright}{\kern0pt}{\isacharbrackright}{\kern0pt}\isanewline}%
\SNIP{lemmas:cps23-40}{%
\ \ \ \ StrictRefEq\isactrlsub O\isactrlsub b\isactrlsub j\isactrlsub e\isactrlsub c\isactrlsub t{\isacharunderscore}{\kern0pt}strict{\isadigit{2}}\ {\isacharbrackleft}{\kern0pt}of\ {\isachardoublequoteopen}x{\isacharcolon}{\kern0pt}{\isacharcolon}{\kern0pt}ABSSensor{\isachardoublequoteclose}{\isacharcomma}{\kern0pt}\ simplified\ StrictRefEq\isactrlsub O\isactrlsub b\isactrlsub j\isactrlsub e\isactrlsub c\isactrlsub t\isactrlsub {\isacharunderscore}{\kern0pt}\isactrlsub A\isactrlsub B\isactrlsub S\isactrlsub S\isactrlsub e\isactrlsub n\isactrlsub s\isactrlsub o\isactrlsub r{\isacharbrackleft}{\kern0pt}symmetric{\isacharbrackright}{\kern0pt}{\isacharbrackright}{\kern0pt}\isanewline}%
\SNIP{lemmas:cps23-41}{%
\ \ \ \ cp{\isacharunderscore}{\kern0pt}StrictRefEq\isactrlsub O\isactrlsub b\isactrlsub j\isactrlsub e\isactrlsub c\isactrlsub t{\isacharbrackleft}{\kern0pt}of\ {\isachardoublequoteopen}x{\isacharcolon}{\kern0pt}{\isacharcolon}{\kern0pt}ABSSensor{\isachardoublequoteclose}\ {\isachardoublequoteopen}y{\isacharcolon}{\kern0pt}{\isacharcolon}{\kern0pt}ABSSensor{\isachardoublequoteclose}\ {\isachardoublequoteopen}{\isasymtau}{\isacharcolon}{\kern0pt}{\isacharcolon}{\kern0pt}{\isasymAA}\ st{\isachardoublequoteclose}{\isacharcomma}{\kern0pt}\isanewline}%
\SNIP{lemmas:cps23-42}{%
\ \ \ \ \ \ \ \ \ \ \ \ \ \ \ \ \ \ \ \ simplified\ StrictRefEq\isactrlsub O\isactrlsub b\isactrlsub j\isactrlsub e\isactrlsub c\isactrlsub t\isactrlsub {\isacharunderscore}{\kern0pt}\isactrlsub A\isactrlsub B\isactrlsub S\isactrlsub S\isactrlsub e\isactrlsub n\isactrlsub s\isactrlsub o\isactrlsub r{\isacharbrackleft}{\kern0pt}symmetric{\isacharbrackright}{\kern0pt}{\isacharbrackright}{\kern0pt}\isanewline}%
\SNIP{lemmas:cps23-43}{%
\ \ \ \ cp{\isacharunderscore}{\kern0pt}StrictRefEq\isactrlsub O\isactrlsub b\isactrlsub j\isactrlsub e\isactrlsub c\isactrlsub t{\isacharbrackleft}{\kern0pt}of\ {\isachardoublequoteopen}x{\isacharcolon}{\kern0pt}{\isacharcolon}{\kern0pt}BrakeCaliper{\isachardoublequoteclose}\ {\isachardoublequoteopen}y{\isacharcolon}{\kern0pt}{\isacharcolon}{\kern0pt}BrakeCaliper{\isachardoublequoteclose}\ {\isachardoublequoteopen}{\isasymtau}{\isacharcolon}{\kern0pt}{\isacharcolon}{\kern0pt}{\isasymAA}\ st{\isachardoublequoteclose}{\isacharcomma}{\kern0pt}\isanewline}%
\SNIP{lemmas:cps23-44}{%
\ \ \ \ \ \ \ \ \ \ \ \ \ \ \ \ \ \ \ \ simplified\ StrictRefEq\isactrlsub O\isactrlsub b\isactrlsub j\isactrlsub e\isactrlsub c\isactrlsub t\isactrlsub {\isacharunderscore}{\kern0pt}\isactrlsub B\isactrlsub r\isactrlsub a\isactrlsub k\isactrlsub e\isactrlsub C\isactrlsub a\isactrlsub l\isactrlsub i\isactrlsub p\isactrlsub e\isactrlsub r{\isacharbrackleft}{\kern0pt}symmetric{\isacharbrackright}{\kern0pt}{\isacharbrackright}{\kern0pt}\isanewline}%
\SNIP{lemmas:cps23-45}{%
\ \ \ \ cp{\isacharunderscore}{\kern0pt}intro{\isacharparenleft}{\kern0pt}{\isadigit{9}}{\isacharparenright}{\kern0pt}\ {\isacharbrackleft}{\kern0pt}of\ {\isachardoublequoteopen}C{\isacharcolon}{\kern0pt}{\isacharcolon}{\kern0pt}BrakeCaliper\ {\isasymRightarrow}\ BrakeCaliper{\isachardoublequoteclose}\isanewline}%
\SNIP{lemmas:cps23-46}{%
\ \ \ \ \ \ \ \ \ \ \ \ \ \ \ \ \ \ \ \ \ \ {\isachardoublequoteopen}D{\isacharcolon}{\kern0pt}{\isacharcolon}{\kern0pt}BrakeCaliper\ {\isasymRightarrow}\ BrakeCaliper{\isachardoublequoteclose}{\isacharcomma}{\kern0pt}\isanewline}%
\SNIP{lemmas:cps23-47}{%
\ \ \ \ \ \ \ \ \ \ \ \ \ \ \ \ \ \ \ \ simplified\ StrictRefEq\isactrlsub O\isactrlsub b\isactrlsub j\isactrlsub e\isactrlsub c\isactrlsub t\isactrlsub {\isacharunderscore}{\kern0pt}\isactrlsub B\isactrlsub r\isactrlsub a\isactrlsub k\isactrlsub e\isactrlsub C\isactrlsub a\isactrlsub l\isactrlsub i\isactrlsub p\isactrlsub e\isactrlsub r{\isacharbrackleft}{\kern0pt}symmetric{\isacharbrackright}{\kern0pt}\ {\isacharbrackright}{\kern0pt}\isanewline}%
\SNIP{lemmas:cps23-48}{%
\ \ \ \ StrictRefEq\isactrlsub O\isactrlsub b\isactrlsub j\isactrlsub e\isactrlsub c\isactrlsub t{\isacharunderscore}{\kern0pt}def\ \ \ \ \ {\isacharbrackleft}{\kern0pt}of\ {\isachardoublequoteopen}x{\isacharcolon}{\kern0pt}{\isacharcolon}{\kern0pt}BrakeCaliper{\isachardoublequoteclose}\ {\isachardoublequoteopen}y{\isacharcolon}{\kern0pt}{\isacharcolon}{\kern0pt}BrakeCaliper{\isachardoublequoteclose}{\isacharcomma}{\kern0pt}\isanewline}%
\SNIP{lemmas:cps23-49}{%
\ \ \ \ \ \ \ \ \ \ \ \ \ \ \ \ \ \ \ \ simplified\ StrictRefEq\isactrlsub O\isactrlsub b\isactrlsub j\isactrlsub e\isactrlsub c\isactrlsub t\isactrlsub {\isacharunderscore}{\kern0pt}\isactrlsub B\isactrlsub r\isactrlsub a\isactrlsub k\isactrlsub e\isactrlsub C\isactrlsub a\isactrlsub l\isactrlsub i\isactrlsub p\isactrlsub e\isactrlsub r{\isacharbrackleft}{\kern0pt}symmetric{\isacharbrackright}{\kern0pt}{\isacharbrackright}{\kern0pt}\isanewline}%
\SNIP{lemmas:cps23-50}{%
\ \ \ \ StrictRefEq\isactrlsub O\isactrlsub b\isactrlsub j\isactrlsub e\isactrlsub c\isactrlsub t{\isacharunderscore}{\kern0pt}defargs\ {\isacharbrackleft}{\kern0pt}of\ {\isacharunderscore}{\kern0pt}\ {\isachardoublequoteopen}x{\isacharcolon}{\kern0pt}{\isacharcolon}{\kern0pt}BrakeCaliper{\isachardoublequoteclose}\ {\isachardoublequoteopen}y{\isacharcolon}{\kern0pt}{\isacharcolon}{\kern0pt}BrakeCaliper{\isachardoublequoteclose}{\isacharcomma}{\kern0pt}\isanewline}%
\SNIP{lemmas:cps23-51}{%
\ \ \ \ \ \ \ \ \ \ \ \ \ \ \ \ \ \ \ \ simplified\ StrictRefEq\isactrlsub O\isactrlsub b\isactrlsub j\isactrlsub e\isactrlsub c\isactrlsub t\isactrlsub {\isacharunderscore}{\kern0pt}\isactrlsub B\isactrlsub r\isactrlsub a\isactrlsub k\isactrlsub e\isactrlsub C\isactrlsub a\isactrlsub l\isactrlsub i\isactrlsub p\isactrlsub e\isactrlsub r{\isacharbrackleft}{\kern0pt}symmetric{\isacharbrackright}{\kern0pt}{\isacharbrackright}{\kern0pt}\isanewline}%
\SNIP{lemmas:cps23-52}{%
\ \ \ \ StrictRefEq\isactrlsub O\isactrlsub b\isactrlsub j\isactrlsub e\isactrlsub c\isactrlsub t{\isacharunderscore}{\kern0pt}strict{\isadigit{1}}\ {\isacharbrackleft}{\kern0pt}of\ {\isachardoublequoteopen}x{\isacharcolon}{\kern0pt}{\isacharcolon}{\kern0pt}BrakeCaliper{\isachardoublequoteclose}{\isacharcomma}{\kern0pt}\isanewline}%
\SNIP{lemmas:cps23-53}{%
\ \ \ \ \ \ \ \ \ \ \ \ \ \ \ \ \ \ \ \ simplified\ StrictRefEq\isactrlsub O\isactrlsub b\isactrlsub j\isactrlsub e\isactrlsub c\isactrlsub t\isactrlsub {\isacharunderscore}{\kern0pt}\isactrlsub B\isactrlsub r\isactrlsub a\isactrlsub k\isactrlsub e\isactrlsub C\isactrlsub a\isactrlsub l\isactrlsub i\isactrlsub p\isactrlsub e\isactrlsub r{\isacharbrackleft}{\kern0pt}symmetric{\isacharbrackright}{\kern0pt}{\isacharbrackright}{\kern0pt}\isanewline}%
\SNIP{lemmas:cps23-54}{%
\ \ \ \ StrictRefEq\isactrlsub O\isactrlsub b\isactrlsub j\isactrlsub e\isactrlsub c\isactrlsub t{\isacharunderscore}{\kern0pt}strict{\isadigit{2}}\ {\isacharbrackleft}{\kern0pt}of\ {\isachardoublequoteopen}x{\isacharcolon}{\kern0pt}{\isacharcolon}{\kern0pt}BrakeCaliper{\isachardoublequoteclose}{\isacharcomma}{\kern0pt}\isanewline}%
\SNIP{lemmas:cps23-55}{%
\ \ \ \ \ \ \ \ \ \ \ \ \ \ \ \ \ \ \ \ simplified\ StrictRefEq\isactrlsub O\isactrlsub b\isactrlsub j\isactrlsub e\isactrlsub c\isactrlsub t\isactrlsub {\isacharunderscore}{\kern0pt}\isactrlsub B\isactrlsub r\isactrlsub a\isactrlsub k\isactrlsub e\isactrlsub C\isactrlsub a\isactrlsub l\isactrlsub i\isactrlsub p\isactrlsub e\isactrlsub r{\isacharbrackleft}{\kern0pt}symmetric{\isacharbrackright}{\kern0pt}{\isacharbrackright}{\kern0pt}\isanewline}%
\SNIP{lemmas:cps23-56}{%
\ \ \ \ cp{\isacharunderscore}{\kern0pt}StrictRefEq\isactrlsub O\isactrlsub b\isactrlsub j\isactrlsub e\isactrlsub c\isactrlsub t{\isacharbrackleft}{\kern0pt}of\ {\isachardoublequoteopen}x{\isacharcolon}{\kern0pt}{\isacharcolon}{\kern0pt}BrakeCaliper{\isachardoublequoteclose}\ {\isachardoublequoteopen}y{\isacharcolon}{\kern0pt}{\isacharcolon}{\kern0pt}BrakeCaliper{\isachardoublequoteclose}\ {\isachardoublequoteopen}{\isasymtau}{\isacharcolon}{\kern0pt}{\isacharcolon}{\kern0pt}{\isasymAA}\ st{\isachardoublequoteclose}{\isacharcomma}{\kern0pt}\isanewline}%
\SNIP{lemmas:cps23-57}{%
\ \ \ \ \ \ \ \ \ \ \ \ \ \ \ \ \ \ \ \ simplified\ StrictRefEq\isactrlsub O\isactrlsub b\isactrlsub j\isactrlsub e\isactrlsub c\isactrlsub t\isactrlsub {\isacharunderscore}{\kern0pt}\isactrlsub B\isactrlsub r\isactrlsub a\isactrlsub k\isactrlsub e\isactrlsub C\isactrlsub a\isactrlsub l\isactrlsub i\isactrlsub p\isactrlsub e\isactrlsub r{\isacharbrackleft}{\kern0pt}symmetric{\isacharbrackright}{\kern0pt}{\isacharbrackright}{\kern0pt}\isanewline}%
\SNIP{lemmas:cps23-58}{%
\ \ \ \ cp{\isacharunderscore}{\kern0pt}StrictRefEq\isactrlsub O\isactrlsub b\isactrlsub j\isactrlsub e\isactrlsub c\isactrlsub t{\isacharbrackleft}{\kern0pt}of\ {\isachardoublequoteopen}x{\isacharcolon}{\kern0pt}{\isacharcolon}{\kern0pt}BrakeHose{\isachardoublequoteclose}\ {\isachardoublequoteopen}y{\isacharcolon}{\kern0pt}{\isacharcolon}{\kern0pt}BrakeHose{\isachardoublequoteclose}\ {\isachardoublequoteopen}{\isasymtau}{\isacharcolon}{\kern0pt}{\isacharcolon}{\kern0pt}{\isasymAA}\ st{\isachardoublequoteclose}{\isacharcomma}{\kern0pt}\isanewline}%
\SNIP{lemmas:cps23-59}{%
\ \ \ \ \ \ \ \ \ \ \ \ \ \ \ \ \ \ \ \ simplified\ StrictRefEq\isactrlsub O\isactrlsub b\isactrlsub j\isactrlsub e\isactrlsub c\isactrlsub t\isactrlsub {\isacharunderscore}{\kern0pt}\isactrlsub B\isactrlsub r\isactrlsub a\isactrlsub k\isactrlsub e\isactrlsub H\isactrlsub o\isactrlsub s\isactrlsub e{\isacharbrackleft}{\kern0pt}symmetric{\isacharbrackright}{\kern0pt}{\isacharbrackright}{\kern0pt}\isanewline}%
\SNIP{lemmas:cps23-60}{%
\ \ \ \ cp{\isacharunderscore}{\kern0pt}intro{\isacharparenleft}{\kern0pt}{\isadigit{9}}{\isacharparenright}{\kern0pt}\ {\isacharbrackleft}{\kern0pt}of\ {\isachardoublequoteopen}C{\isacharcolon}{\kern0pt}{\isacharcolon}{\kern0pt}BrakeHose\ {\isasymRightarrow}\ BrakeHose{\isachardoublequoteclose}\ {\isachardoublequoteopen}D{\isacharcolon}{\kern0pt}{\isacharcolon}{\kern0pt}BrakeHose\ {\isasymRightarrow}\ BrakeHose{\isachardoublequoteclose}{\isacharcomma}{\kern0pt}\isanewline}%
\SNIP{lemmas:cps23-61}{%
\ \ \ \ \ \ \ \ \ \ \ \ \ \ \ \ \ \ \ \ simplified\ StrictRefEq\isactrlsub O\isactrlsub b\isactrlsub j\isactrlsub e\isactrlsub c\isactrlsub t\isactrlsub {\isacharunderscore}{\kern0pt}\isactrlsub B\isactrlsub r\isactrlsub a\isactrlsub k\isactrlsub e\isactrlsub H\isactrlsub o\isactrlsub s\isactrlsub e{\isacharbrackleft}{\kern0pt}symmetric{\isacharbrackright}{\kern0pt}\ {\isacharbrackright}{\kern0pt}\isanewline}%
\SNIP{lemmas:cps23-62}{%
\ \ \ \ StrictRefEq\isactrlsub O\isactrlsub b\isactrlsub j\isactrlsub e\isactrlsub c\isactrlsub t{\isacharunderscore}{\kern0pt}def\ \ \ \ \ {\isacharbrackleft}{\kern0pt}of\ {\isachardoublequoteopen}x{\isacharcolon}{\kern0pt}{\isacharcolon}{\kern0pt}BrakeHose{\isachardoublequoteclose}\ {\isachardoublequoteopen}y{\isacharcolon}{\kern0pt}{\isacharcolon}{\kern0pt}BrakeHose{\isachardoublequoteclose}{\isacharcomma}{\kern0pt}\isanewline}%
\SNIP{lemmas:cps23-63}{%
\ \ \ \ \ \ \ \ \ \ \ \ \ \ \ \ \ \ \ \ simplified\ StrictRefEq\isactrlsub O\isactrlsub b\isactrlsub j\isactrlsub e\isactrlsub c\isactrlsub t\isactrlsub {\isacharunderscore}{\kern0pt}\isactrlsub B\isactrlsub r\isactrlsub a\isactrlsub k\isactrlsub e\isactrlsub H\isactrlsub o\isactrlsub s\isactrlsub e{\isacharbrackleft}{\kern0pt}symmetric{\isacharbrackright}{\kern0pt}{\isacharbrackright}{\kern0pt}\isanewline}%
\SNIP{lemmas:cps23-64}{%
\ \ \ \ StrictRefEq\isactrlsub O\isactrlsub b\isactrlsub j\isactrlsub e\isactrlsub c\isactrlsub t{\isacharunderscore}{\kern0pt}defargs\ {\isacharbrackleft}{\kern0pt}of\ {\isacharunderscore}{\kern0pt}\ {\isachardoublequoteopen}x{\isacharcolon}{\kern0pt}{\isacharcolon}{\kern0pt}BrakeHose{\isachardoublequoteclose}\ {\isachardoublequoteopen}y{\isacharcolon}{\kern0pt}{\isacharcolon}{\kern0pt}BrakeHose{\isachardoublequoteclose}{\isacharcomma}{\kern0pt}\isanewline}%
\SNIP{lemmas:cps23-65}{%
\ \ \ \ \ \ \ \ \ \ \ \ \ \ \ \ \ \ \ \ simplified\ StrictRefEq\isactrlsub O\isactrlsub b\isactrlsub j\isactrlsub e\isactrlsub c\isactrlsub t\isactrlsub {\isacharunderscore}{\kern0pt}\isactrlsub B\isactrlsub r\isactrlsub a\isactrlsub k\isactrlsub e\isactrlsub H\isactrlsub o\isactrlsub s\isactrlsub e{\isacharbrackleft}{\kern0pt}symmetric{\isacharbrackright}{\kern0pt}{\isacharbrackright}{\kern0pt}\isanewline}%
\SNIP{lemmas:cps23-66}{%
\ \ \ \ StrictRefEq\isactrlsub O\isactrlsub b\isactrlsub j\isactrlsub e\isactrlsub c\isactrlsub t{\isacharunderscore}{\kern0pt}strict{\isadigit{1}}\ {\isacharbrackleft}{\kern0pt}of\ {\isachardoublequoteopen}x{\isacharcolon}{\kern0pt}{\isacharcolon}{\kern0pt}BrakeHose{\isachardoublequoteclose}{\isacharcomma}{\kern0pt}\ simplified\ StrictRefEq\isactrlsub O\isactrlsub b\isactrlsub j\isactrlsub e\isactrlsub c\isactrlsub t\isactrlsub {\isacharunderscore}{\kern0pt}\isactrlsub B\isactrlsub r\isactrlsub a\isactrlsub k\isactrlsub e\isactrlsub H\isactrlsub o\isactrlsub s\isactrlsub e{\isacharbrackleft}{\kern0pt}symmetric{\isacharbrackright}{\kern0pt}{\isacharbrackright}{\kern0pt}\isanewline}%
\SNIP{lemmas:cps23-67}{%
\ \ \ \ StrictRefEq\isactrlsub O\isactrlsub b\isactrlsub j\isactrlsub e\isactrlsub c\isactrlsub t{\isacharunderscore}{\kern0pt}strict{\isadigit{2}}\ {\isacharbrackleft}{\kern0pt}of\ {\isachardoublequoteopen}x{\isacharcolon}{\kern0pt}{\isacharcolon}{\kern0pt}BrakeHose{\isachardoublequoteclose}{\isacharcomma}{\kern0pt}\ simplified\ StrictRefEq\isactrlsub O\isactrlsub b\isactrlsub j\isactrlsub e\isactrlsub c\isactrlsub t\isactrlsub {\isacharunderscore}{\kern0pt}\isactrlsub B\isactrlsub r\isactrlsub a\isactrlsub k\isactrlsub e\isactrlsub H\isactrlsub o\isactrlsub s\isactrlsub e{\isacharbrackleft}{\kern0pt}symmetric{\isacharbrackright}{\kern0pt}{\isacharbrackright}{\kern0pt}\isanewline}%
\SNIP{lemmas:cps23-68}{%
\ \ \ \ cp{\isacharunderscore}{\kern0pt}StrictRefEq\isactrlsub O\isactrlsub b\isactrlsub j\isactrlsub e\isactrlsub c\isactrlsub t{\isacharbrackleft}{\kern0pt}of\ {\isachardoublequoteopen}x{\isacharcolon}{\kern0pt}{\isacharcolon}{\kern0pt}BrakeHose{\isachardoublequoteclose}\ {\isachardoublequoteopen}y{\isacharcolon}{\kern0pt}{\isacharcolon}{\kern0pt}BrakeHose{\isachardoublequoteclose}\ {\isachardoublequoteopen}{\isasymtau}{\isacharcolon}{\kern0pt}{\isacharcolon}{\kern0pt}{\isasymAA}\ st{\isachardoublequoteclose}{\isacharcomma}{\kern0pt}\isanewline}%
\SNIP{lemmas:cps23-69}{%
\ \ \ \ \ \ \ \ \ \ \ \ \ \ \ \ \ \ \ \ simplified\ StrictRefEq\isactrlsub O\isactrlsub b\isactrlsub j\isactrlsub e\isactrlsub c\isactrlsub t\isactrlsub {\isacharunderscore}{\kern0pt}\isactrlsub B\isactrlsub r\isactrlsub a\isactrlsub k\isactrlsub e\isactrlsub H\isactrlsub o\isactrlsub s\isactrlsub e{\isacharbrackleft}{\kern0pt}symmetric{\isacharbrackright}{\kern0pt}{\isacharbrackright}{\kern0pt}\isanewline}%
\SNIP{lemmas:cps23-70}{%
\ \ \ \ cp{\isacharunderscore}{\kern0pt}StrictRefEq\isactrlsub O\isactrlsub b\isactrlsub j\isactrlsub e\isactrlsub c\isactrlsub t{\isacharbrackleft}{\kern0pt}of\ {\isachardoublequoteopen}x{\isacharcolon}{\kern0pt}{\isacharcolon}{\kern0pt}BrakeDisk{\isachardoublequoteclose}\ {\isachardoublequoteopen}y{\isacharcolon}{\kern0pt}{\isacharcolon}{\kern0pt}BrakeDisk{\isachardoublequoteclose}\ {\isachardoublequoteopen}{\isasymtau}{\isacharcolon}{\kern0pt}{\isacharcolon}{\kern0pt}{\isasymAA}\ st{\isachardoublequoteclose}{\isacharcomma}{\kern0pt}\isanewline}%
\SNIP{lemmas:cps23-71}{%
\ \ \ \ \ \ \ \ \ \ \ \ \ \ \ \ \ \ \ \ simplified\ StrictRefEq\isactrlsub O\isactrlsub b\isactrlsub j\isactrlsub e\isactrlsub c\isactrlsub t\isactrlsub {\isacharunderscore}{\kern0pt}\isactrlsub B\isactrlsub r\isactrlsub a\isactrlsub k\isactrlsub e\isactrlsub D\isactrlsub i\isactrlsub s\isactrlsub k{\isacharbrackleft}{\kern0pt}symmetric{\isacharbrackright}{\kern0pt}{\isacharbrackright}{\kern0pt}\isanewline}%
\SNIP{lemmas:cps23-72}{%
\ \ \ \ cp{\isacharunderscore}{\kern0pt}intro{\isacharparenleft}{\kern0pt}{\isadigit{9}}{\isacharparenright}{\kern0pt}\ {\isacharbrackleft}{\kern0pt}of\ {\isachardoublequoteopen}C{\isacharcolon}{\kern0pt}{\isacharcolon}{\kern0pt}BrakeDisk\ {\isasymRightarrow}\ BrakeDisk{\isachardoublequoteclose}\ {\isachardoublequoteopen}D{\isacharcolon}{\kern0pt}{\isacharcolon}{\kern0pt}BrakeDisk\ {\isasymRightarrow}\ BrakeDisk{\isachardoublequoteclose}{\isacharcomma}{\kern0pt}\isanewline}%
\SNIP{lemmas:cps23-73}{%
\ \ \ \ \ \ \ \ \ \ \ \ \ \ \ \ \ \ \ \ simplified\ StrictRefEq\isactrlsub O\isactrlsub b\isactrlsub j\isactrlsub e\isactrlsub c\isactrlsub t\isactrlsub {\isacharunderscore}{\kern0pt}\isactrlsub B\isactrlsub r\isactrlsub a\isactrlsub k\isactrlsub e\isactrlsub D\isactrlsub i\isactrlsub s\isactrlsub k{\isacharbrackleft}{\kern0pt}symmetric{\isacharbrackright}{\kern0pt}\ {\isacharbrackright}{\kern0pt}\isanewline}%
\SNIP{lemmas:cps23-74}{%
\ \ \ \ StrictRefEq\isactrlsub O\isactrlsub b\isactrlsub j\isactrlsub e\isactrlsub c\isactrlsub t{\isacharunderscore}{\kern0pt}def\ \ \ \ \ {\isacharbrackleft}{\kern0pt}of\ {\isachardoublequoteopen}x{\isacharcolon}{\kern0pt}{\isacharcolon}{\kern0pt}BrakeDisk{\isachardoublequoteclose}\ {\isachardoublequoteopen}y{\isacharcolon}{\kern0pt}{\isacharcolon}{\kern0pt}BrakeDisk{\isachardoublequoteclose}{\isacharcomma}{\kern0pt}\isanewline}%
\SNIP{lemmas:cps23-75}{%
\ \ \ \ \ \ \ \ \ \ \ \ \ \ \ \ \ \ \ \ simplified\ StrictRefEq\isactrlsub O\isactrlsub b\isactrlsub j\isactrlsub e\isactrlsub c\isactrlsub t\isactrlsub {\isacharunderscore}{\kern0pt}\isactrlsub B\isactrlsub r\isactrlsub a\isactrlsub k\isactrlsub e\isactrlsub D\isactrlsub i\isactrlsub s\isactrlsub k{\isacharbrackleft}{\kern0pt}symmetric{\isacharbrackright}{\kern0pt}{\isacharbrackright}{\kern0pt}\isanewline}%
\SNIP{lemmas:cps23-76}{%
\ \ \ \ StrictRefEq\isactrlsub O\isactrlsub b\isactrlsub j\isactrlsub e\isactrlsub c\isactrlsub t{\isacharunderscore}{\kern0pt}defargs\ {\isacharbrackleft}{\kern0pt}of\ {\isacharunderscore}{\kern0pt}\ {\isachardoublequoteopen}x{\isacharcolon}{\kern0pt}{\isacharcolon}{\kern0pt}BrakeDisk{\isachardoublequoteclose}\ {\isachardoublequoteopen}y{\isacharcolon}{\kern0pt}{\isacharcolon}{\kern0pt}BrakeDisk{\isachardoublequoteclose}{\isacharcomma}{\kern0pt}\isanewline}%
\SNIP{lemmas:cps23-77}{%
\ \ \ \ \ \ \ \ \ \ \ \ \ \ \ \ \ \ \ \ simplified\ StrictRefEq\isactrlsub O\isactrlsub b\isactrlsub j\isactrlsub e\isactrlsub c\isactrlsub t\isactrlsub {\isacharunderscore}{\kern0pt}\isactrlsub B\isactrlsub r\isactrlsub a\isactrlsub k\isactrlsub e\isactrlsub D\isactrlsub i\isactrlsub s\isactrlsub k{\isacharbrackleft}{\kern0pt}symmetric{\isacharbrackright}{\kern0pt}{\isacharbrackright}{\kern0pt}\isanewline}%
\SNIP{lemmas:cps23-78}{%
\ \ \ \ StrictRefEq\isactrlsub O\isactrlsub b\isactrlsub j\isactrlsub e\isactrlsub c\isactrlsub t{\isacharunderscore}{\kern0pt}strict{\isadigit{1}}\ {\isacharbrackleft}{\kern0pt}of\ {\isachardoublequoteopen}x{\isacharcolon}{\kern0pt}{\isacharcolon}{\kern0pt}BrakeDisk{\isachardoublequoteclose}{\isacharcomma}{\kern0pt}\ simplified\ StrictRefEq\isactrlsub O\isactrlsub b\isactrlsub j\isactrlsub e\isactrlsub c\isactrlsub t\isactrlsub {\isacharunderscore}{\kern0pt}\isactrlsub B\isactrlsub r\isactrlsub a\isactrlsub k\isactrlsub e\isactrlsub D\isactrlsub i\isactrlsub s\isactrlsub k{\isacharbrackleft}{\kern0pt}symmetric{\isacharbrackright}{\kern0pt}{\isacharbrackright}{\kern0pt}\isanewline}%
\SNIP{lemmas:cps23-79}{%
\ \ \ \ StrictRefEq\isactrlsub O\isactrlsub b\isactrlsub j\isactrlsub e\isactrlsub c\isactrlsub t{\isacharunderscore}{\kern0pt}strict{\isadigit{2}}\ {\isacharbrackleft}{\kern0pt}of\ {\isachardoublequoteopen}x{\isacharcolon}{\kern0pt}{\isacharcolon}{\kern0pt}BrakeDisk{\isachardoublequoteclose}{\isacharcomma}{\kern0pt}\ simplified\ StrictRefEq\isactrlsub O\isactrlsub b\isactrlsub j\isactrlsub e\isactrlsub c\isactrlsub t\isactrlsub {\isacharunderscore}{\kern0pt}\isactrlsub B\isactrlsub r\isactrlsub a\isactrlsub k\isactrlsub e\isactrlsub D\isactrlsub i\isactrlsub s\isactrlsub k{\isacharbrackleft}{\kern0pt}symmetric{\isacharbrackright}{\kern0pt}{\isacharbrackright}{\kern0pt}\isanewline}%
\SNIP{lemmas:cps23-80}{%
\ \ \ \ cp{\isacharunderscore}{\kern0pt}StrictRefEq\isactrlsub O\isactrlsub b\isactrlsub j\isactrlsub e\isactrlsub c\isactrlsub t{\isacharbrackleft}{\kern0pt}of\ {\isachardoublequoteopen}x{\isacharcolon}{\kern0pt}{\isacharcolon}{\kern0pt}BrakeDisk{\isachardoublequoteclose}\ {\isachardoublequoteopen}y{\isacharcolon}{\kern0pt}{\isacharcolon}{\kern0pt}BrakeDisk{\isachardoublequoteclose}\ {\isachardoublequoteopen}{\isasymtau}{\isacharcolon}{\kern0pt}{\isacharcolon}{\kern0pt}{\isasymAA}\ st{\isachardoublequoteclose}{\isacharcomma}{\kern0pt}\isanewline}%
\SNIP{lemmas:cps23-81}{%
\ \ \ \ \ \ \ \ \ \ \ \ \ \ \ \ \ \ \ \ simplified\ StrictRefEq\isactrlsub O\isactrlsub b\isactrlsub j\isactrlsub e\isactrlsub c\isactrlsub t\isactrlsub {\isacharunderscore}{\kern0pt}\isactrlsub B\isactrlsub r\isactrlsub a\isactrlsub k\isactrlsub e\isactrlsub D\isactrlsub i\isactrlsub s\isactrlsub k{\isacharbrackleft}{\kern0pt}symmetric{\isacharbrackright}{\kern0pt}{\isacharbrackright}{\kern0pt}\isanewline}%
\SNIP{lemmas:cps23-82}{%
\ \ \ \ cp{\isacharunderscore}{\kern0pt}StrictRefEq\isactrlsub O\isactrlsub b\isactrlsub j\isactrlsub e\isactrlsub c\isactrlsub t{\isacharbrackleft}{\kern0pt}of\ {\isachardoublequoteopen}x{\isacharcolon}{\kern0pt}{\isacharcolon}{\kern0pt}BrakePad{\isachardoublequoteclose}\ {\isachardoublequoteopen}y{\isacharcolon}{\kern0pt}{\isacharcolon}{\kern0pt}BrakePad{\isachardoublequoteclose}\ {\isachardoublequoteopen}{\isasymtau}{\isacharcolon}{\kern0pt}{\isacharcolon}{\kern0pt}{\isasymAA}\ st{\isachardoublequoteclose}{\isacharcomma}{\kern0pt}\isanewline}%
\SNIP{lemmas:cps23-83}{%
\ \ \ \ \ \ \ \ \ \ \ \ \ \ \ \ \ \ \ \ simplified\ StrictRefEq\isactrlsub O\isactrlsub b\isactrlsub j\isactrlsub e\isactrlsub c\isactrlsub t\isactrlsub {\isacharunderscore}{\kern0pt}\isactrlsub B\isactrlsub r\isactrlsub a\isactrlsub k\isactrlsub e\isactrlsub P\isactrlsub a\isactrlsub d{\isacharbrackleft}{\kern0pt}symmetric{\isacharbrackright}{\kern0pt}{\isacharbrackright}{\kern0pt}\isanewline}%
\SNIP{lemmas:cps23-84}{%
\ \ \ \ cp{\isacharunderscore}{\kern0pt}intro{\isacharparenleft}{\kern0pt}{\isadigit{9}}{\isacharparenright}{\kern0pt}\ {\isacharbrackleft}{\kern0pt}of\ {\isachardoublequoteopen}C{\isacharcolon}{\kern0pt}{\isacharcolon}{\kern0pt}BrakePad\ {\isasymRightarrow}\ BrakePad{\isachardoublequoteclose}\ {\isachardoublequoteopen}D{\isacharcolon}{\kern0pt}{\isacharcolon}{\kern0pt}BrakePad\ {\isasymRightarrow}\ BrakePad{\isachardoublequoteclose}{\isacharcomma}{\kern0pt}\isanewline}%
\SNIP{lemmas:cps23-85}{%
\ \ \ \ \ \ \ \ \ \ \ \ \ \ \ \ \ \ \ \ simplified\ StrictRefEq\isactrlsub O\isactrlsub b\isactrlsub j\isactrlsub e\isactrlsub c\isactrlsub t\isactrlsub {\isacharunderscore}{\kern0pt}\isactrlsub B\isactrlsub r\isactrlsub a\isactrlsub k\isactrlsub e\isactrlsub P\isactrlsub a\isactrlsub d{\isacharbrackleft}{\kern0pt}symmetric{\isacharbrackright}{\kern0pt}\ {\isacharbrackright}{\kern0pt}\isanewline}%
\SNIP{lemmas:cps23-86}{%
\ \ \ \ StrictRefEq\isactrlsub O\isactrlsub b\isactrlsub j\isactrlsub e\isactrlsub c\isactrlsub t{\isacharunderscore}{\kern0pt}def\ \ \ \ \ {\isacharbrackleft}{\kern0pt}of\ {\isachardoublequoteopen}x{\isacharcolon}{\kern0pt}{\isacharcolon}{\kern0pt}BrakePad{\isachardoublequoteclose}\ {\isachardoublequoteopen}y{\isacharcolon}{\kern0pt}{\isacharcolon}{\kern0pt}BrakePad{\isachardoublequoteclose}{\isacharcomma}{\kern0pt}\isanewline}%
\SNIP{lemmas:cps23-87}{%
\ \ \ \ \ \ \ \ \ \ \ \ \ \ \ \ \ \ \ \ simplified\ StrictRefEq\isactrlsub O\isactrlsub b\isactrlsub j\isactrlsub e\isactrlsub c\isactrlsub t\isactrlsub {\isacharunderscore}{\kern0pt}\isactrlsub B\isactrlsub r\isactrlsub a\isactrlsub k\isactrlsub e\isactrlsub P\isactrlsub a\isactrlsub d{\isacharbrackleft}{\kern0pt}symmetric{\isacharbrackright}{\kern0pt}{\isacharbrackright}{\kern0pt}\isanewline}%
\SNIP{lemmas:cps23-88}{%
\ \ \ \ StrictRefEq\isactrlsub O\isactrlsub b\isactrlsub j\isactrlsub e\isactrlsub c\isactrlsub t{\isacharunderscore}{\kern0pt}defargs\ {\isacharbrackleft}{\kern0pt}of\ {\isacharunderscore}{\kern0pt}\ {\isachardoublequoteopen}x{\isacharcolon}{\kern0pt}{\isacharcolon}{\kern0pt}BrakePad{\isachardoublequoteclose}\ {\isachardoublequoteopen}y{\isacharcolon}{\kern0pt}{\isacharcolon}{\kern0pt}BrakePad{\isachardoublequoteclose}{\isacharcomma}{\kern0pt}\isanewline}%
\SNIP{lemmas:cps23-89}{%
\ \ \ \ \ \ \ \ \ \ \ \ \ \ \ \ \ \ \ \ simplified\ StrictRefEq\isactrlsub O\isactrlsub b\isactrlsub j\isactrlsub e\isactrlsub c\isactrlsub t\isactrlsub {\isacharunderscore}{\kern0pt}\isactrlsub B\isactrlsub r\isactrlsub a\isactrlsub k\isactrlsub e\isactrlsub P\isactrlsub a\isactrlsub d{\isacharbrackleft}{\kern0pt}symmetric{\isacharbrackright}{\kern0pt}{\isacharbrackright}{\kern0pt}\isanewline}%
\SNIP{lemmas:cps23-90}{%
\ \ \ \ StrictRefEq\isactrlsub O\isactrlsub b\isactrlsub j\isactrlsub e\isactrlsub c\isactrlsub t{\isacharunderscore}{\kern0pt}strict{\isadigit{1}}\ {\isacharbrackleft}{\kern0pt}of\ {\isachardoublequoteopen}x{\isacharcolon}{\kern0pt}{\isacharcolon}{\kern0pt}BrakePad{\isachardoublequoteclose}{\isacharcomma}{\kern0pt}\ simplified\ StrictRefEq\isactrlsub O\isactrlsub b\isactrlsub j\isactrlsub e\isactrlsub c\isactrlsub t\isactrlsub {\isacharunderscore}{\kern0pt}\isactrlsub B\isactrlsub r\isactrlsub a\isactrlsub k\isactrlsub e\isactrlsub P\isactrlsub a\isactrlsub d{\isacharbrackleft}{\kern0pt}symmetric{\isacharbrackright}{\kern0pt}{\isacharbrackright}{\kern0pt}\isanewline}%
\SNIP{lemmas:cps23-91}{%
\ \ \ \ StrictRefEq\isactrlsub O\isactrlsub b\isactrlsub j\isactrlsub e\isactrlsub c\isactrlsub t{\isacharunderscore}{\kern0pt}strict{\isadigit{2}}\ {\isacharbrackleft}{\kern0pt}of\ {\isachardoublequoteopen}x{\isacharcolon}{\kern0pt}{\isacharcolon}{\kern0pt}BrakePad{\isachardoublequoteclose}{\isacharcomma}{\kern0pt}\ simplified\ StrictRefEq\isactrlsub O\isactrlsub b\isactrlsub j\isactrlsub e\isactrlsub c\isactrlsub t\isactrlsub {\isacharunderscore}{\kern0pt}\isactrlsub B\isactrlsub r\isactrlsub a\isactrlsub k\isactrlsub e\isactrlsub P\isactrlsub a\isactrlsub d{\isacharbrackleft}{\kern0pt}symmetric{\isacharbrackright}{\kern0pt}{\isacharbrackright}{\kern0pt}\isanewline}%
\SNIP{lemmas:cps23-92}{%
\ \ \ \ cp{\isacharunderscore}{\kern0pt}StrictRefEq\isactrlsub O\isactrlsub b\isactrlsub j\isactrlsub e\isactrlsub c\isactrlsub t{\isacharbrackleft}{\kern0pt}of\ {\isachardoublequoteopen}x{\isacharcolon}{\kern0pt}{\isacharcolon}{\kern0pt}BrakePad{\isachardoublequoteclose}\ {\isachardoublequoteopen}y{\isacharcolon}{\kern0pt}{\isacharcolon}{\kern0pt}BrakePad{\isachardoublequoteclose}\ {\isachardoublequoteopen}{\isasymtau}{\isacharcolon}{\kern0pt}{\isacharcolon}{\kern0pt}{\isasymAA}\ st{\isachardoublequoteclose}{\isacharcomma}{\kern0pt}\isanewline}%
\SNIP{lemmas:cps23-93}{%
\ \ \ \ \ \ \ \ \ \ \ \ \ \ \ \ \ \ \ \ simplified\ StrictRefEq\isactrlsub O\isactrlsub b\isactrlsub j\isactrlsub e\isactrlsub c\isactrlsub t\isactrlsub {\isacharunderscore}{\kern0pt}\isactrlsub B\isactrlsub r\isactrlsub a\isactrlsub k\isactrlsub e\isactrlsub P\isactrlsub a\isactrlsub d{\isacharbrackleft}{\kern0pt}symmetric{\isacharbrackright}{\kern0pt}{\isacharbrackright}{\kern0pt}\isanewline}%
\SNIP{lemmas:cps23-94}{%
\ \ \ \ cp{\isacharunderscore}{\kern0pt}StrictRefEq\isactrlsub O\isactrlsub b\isactrlsub j\isactrlsub e\isactrlsub c\isactrlsub t{\isacharbrackleft}{\kern0pt}of\ {\isachardoublequoteopen}x{\isacharcolon}{\kern0pt}{\isacharcolon}{\kern0pt}CAD{\isacharunderscore}{\kern0pt}Model{\isachardoublequoteclose}\ {\isachardoublequoteopen}y{\isacharcolon}{\kern0pt}{\isacharcolon}{\kern0pt}CAD{\isacharunderscore}{\kern0pt}Model{\isachardoublequoteclose}\ {\isachardoublequoteopen}{\isasymtau}{\isacharcolon}{\kern0pt}{\isacharcolon}{\kern0pt}{\isasymAA}\ st{\isachardoublequoteclose}{\isacharcomma}{\kern0pt}\isanewline}%
\SNIP{lemmas:cps23-95}{%
\ \ \ \ \ \ \ \ \ \ \ \ \ \ \ \ \ \ \ \ simplified\ StrictRefEq\isactrlsub O\isactrlsub b\isactrlsub j\isactrlsub e\isactrlsub c\isactrlsub t\isactrlsub {\isacharunderscore}{\kern0pt}\isactrlsub C\isactrlsub A\isactrlsub D\isactrlsub {\isacharunderscore}{\kern0pt}\isactrlsub M\isactrlsub o\isactrlsub d\isactrlsub e\isactrlsub l{\isacharbrackleft}{\kern0pt}symmetric{\isacharbrackright}{\kern0pt}{\isacharbrackright}{\kern0pt}\isanewline}%
\SNIP{lemmas:cps23-96}{%
\ \ \ \ cp{\isacharunderscore}{\kern0pt}intro{\isacharparenleft}{\kern0pt}{\isadigit{9}}{\isacharparenright}{\kern0pt}\ {\isacharbrackleft}{\kern0pt}of\ {\isachardoublequoteopen}C{\isacharcolon}{\kern0pt}{\isacharcolon}{\kern0pt}CAD{\isacharunderscore}{\kern0pt}Model\ {\isasymRightarrow}\ CAD{\isacharunderscore}{\kern0pt}Model{\isachardoublequoteclose}\ {\isachardoublequoteopen}D{\isacharcolon}{\kern0pt}{\isacharcolon}{\kern0pt}CAD{\isacharunderscore}{\kern0pt}Model\ {\isasymRightarrow}\ CAD{\isacharunderscore}{\kern0pt}Model{\isachardoublequoteclose}{\isacharcomma}{\kern0pt}\isanewline}%
\SNIP{lemmas:cps23-97}{%
\ \ \ \ \ \ \ \ \ \ \ \ \ \ \ \ \ \ \ \ simplified\ StrictRefEq\isactrlsub O\isactrlsub b\isactrlsub j\isactrlsub e\isactrlsub c\isactrlsub t\isactrlsub {\isacharunderscore}{\kern0pt}\isactrlsub C\isactrlsub A\isactrlsub D\isactrlsub {\isacharunderscore}{\kern0pt}\isactrlsub M\isactrlsub o\isactrlsub d\isactrlsub e\isactrlsub l{\isacharbrackleft}{\kern0pt}symmetric{\isacharbrackright}{\kern0pt}\ {\isacharbrackright}{\kern0pt}\isanewline}%
\SNIP{lemmas:cps23-98}{%
\ \ \ \ StrictRefEq\isactrlsub O\isactrlsub b\isactrlsub j\isactrlsub e\isactrlsub c\isactrlsub t{\isacharunderscore}{\kern0pt}def\ \ \ \ \ {\isacharbrackleft}{\kern0pt}of\ {\isachardoublequoteopen}x{\isacharcolon}{\kern0pt}{\isacharcolon}{\kern0pt}CAD{\isacharunderscore}{\kern0pt}Model{\isachardoublequoteclose}\ {\isachardoublequoteopen}y{\isacharcolon}{\kern0pt}{\isacharcolon}{\kern0pt}CAD{\isacharunderscore}{\kern0pt}Model{\isachardoublequoteclose}{\isacharcomma}{\kern0pt}\isanewline}%
\SNIP{lemmas:cps23-99}{%
\ \ \ \ \ \ \ \ \ \ \ \ \ \ \ \ \ \ \ \ simplified\ StrictRefEq\isactrlsub O\isactrlsub b\isactrlsub j\isactrlsub e\isactrlsub c\isactrlsub t\isactrlsub {\isacharunderscore}{\kern0pt}\isactrlsub C\isactrlsub A\isactrlsub D\isactrlsub {\isacharunderscore}{\kern0pt}\isactrlsub M\isactrlsub o\isactrlsub d\isactrlsub e\isactrlsub l{\isacharbrackleft}{\kern0pt}symmetric{\isacharbrackright}{\kern0pt}{\isacharbrackright}{\kern0pt}\isanewline}%
\SNIP{lemmas:cps23-100}{%
\ \ \ \ StrictRefEq\isactrlsub O\isactrlsub b\isactrlsub j\isactrlsub e\isactrlsub c\isactrlsub t{\isacharunderscore}{\kern0pt}defargs\ {\isacharbrackleft}{\kern0pt}of\ {\isacharunderscore}{\kern0pt}\ {\isachardoublequoteopen}x{\isacharcolon}{\kern0pt}{\isacharcolon}{\kern0pt}CAD{\isacharunderscore}{\kern0pt}Model{\isachardoublequoteclose}\ {\isachardoublequoteopen}y{\isacharcolon}{\kern0pt}{\isacharcolon}{\kern0pt}CAD{\isacharunderscore}{\kern0pt}Model{\isachardoublequoteclose}{\isacharcomma}{\kern0pt}\isanewline}%
\SNIP{lemmas:cps23-101}{%
\ \ \ \ \ \ \ \ \ \ \ \ \ \ \ \ \ \ \ \ simplified\ StrictRefEq\isactrlsub O\isactrlsub b\isactrlsub j\isactrlsub e\isactrlsub c\isactrlsub t\isactrlsub {\isacharunderscore}{\kern0pt}\isactrlsub C\isactrlsub A\isactrlsub D\isactrlsub {\isacharunderscore}{\kern0pt}\isactrlsub M\isactrlsub o\isactrlsub d\isactrlsub e\isactrlsub l{\isacharbrackleft}{\kern0pt}symmetric{\isacharbrackright}{\kern0pt}{\isacharbrackright}{\kern0pt}\isanewline}%
\SNIP{lemmas:cps23-102}{%
\ \ \ \ StrictRefEq\isactrlsub O\isactrlsub b\isactrlsub j\isactrlsub e\isactrlsub c\isactrlsub t{\isacharunderscore}{\kern0pt}strict{\isadigit{1}}\ {\isacharbrackleft}{\kern0pt}of\ {\isachardoublequoteopen}x{\isacharcolon}{\kern0pt}{\isacharcolon}{\kern0pt}CAD{\isacharunderscore}{\kern0pt}Model{\isachardoublequoteclose}{\isacharcomma}{\kern0pt}\ simplified\ StrictRefEq\isactrlsub O\isactrlsub b\isactrlsub j\isactrlsub e\isactrlsub c\isactrlsub t\isactrlsub {\isacharunderscore}{\kern0pt}\isactrlsub C\isactrlsub A\isactrlsub D\isactrlsub {\isacharunderscore}{\kern0pt}\isactrlsub M\isactrlsub o\isactrlsub d\isactrlsub e\isactrlsub l{\isacharbrackleft}{\kern0pt}symmetric{\isacharbrackright}{\kern0pt}{\isacharbrackright}{\kern0pt}\isanewline}%
\SNIP{lemmas:cps23-103}{%
\ \ \ \ StrictRefEq\isactrlsub O\isactrlsub b\isactrlsub j\isactrlsub e\isactrlsub c\isactrlsub t{\isacharunderscore}{\kern0pt}strict{\isadigit{2}}\ {\isacharbrackleft}{\kern0pt}of\ {\isachardoublequoteopen}x{\isacharcolon}{\kern0pt}{\isacharcolon}{\kern0pt}CAD{\isacharunderscore}{\kern0pt}Model{\isachardoublequoteclose}{\isacharcomma}{\kern0pt}\ simplified\ StrictRefEq\isactrlsub O\isactrlsub b\isactrlsub j\isactrlsub e\isactrlsub c\isactrlsub t\isactrlsub {\isacharunderscore}{\kern0pt}\isactrlsub C\isactrlsub A\isactrlsub D\isactrlsub {\isacharunderscore}{\kern0pt}\isactrlsub M\isactrlsub o\isactrlsub d\isactrlsub e\isactrlsub l{\isacharbrackleft}{\kern0pt}symmetric{\isacharbrackright}{\kern0pt}{\isacharbrackright}{\kern0pt}\isanewline}%
\SNIP{lemmas:cps23-104}{%
\ \ \ \ cp{\isacharunderscore}{\kern0pt}StrictRefEq\isactrlsub O\isactrlsub b\isactrlsub j\isactrlsub e\isactrlsub c\isactrlsub t{\isacharbrackleft}{\kern0pt}of\ {\isachardoublequoteopen}x{\isacharcolon}{\kern0pt}{\isacharcolon}{\kern0pt}CAD{\isacharunderscore}{\kern0pt}Model{\isachardoublequoteclose}\ {\isachardoublequoteopen}y{\isacharcolon}{\kern0pt}{\isacharcolon}{\kern0pt}CAD{\isacharunderscore}{\kern0pt}Model{\isachardoublequoteclose}\ {\isachardoublequoteopen}{\isasymtau}{\isacharcolon}{\kern0pt}{\isacharcolon}{\kern0pt}{\isasymAA}\ st{\isachardoublequoteclose}{\isacharcomma}{\kern0pt}\isanewline}%
\SNIP{lemmas:cps23-105}{%
\ \ \ \ \ \ \ \ \ \ \ \ \ \ \ \ \ \ \ \ simplified\ StrictRefEq\isactrlsub O\isactrlsub b\isactrlsub j\isactrlsub e\isactrlsub c\isactrlsub t\isactrlsub {\isacharunderscore}{\kern0pt}\isactrlsub C\isactrlsub A\isactrlsub D\isactrlsub {\isacharunderscore}{\kern0pt}\isactrlsub M\isactrlsub o\isactrlsub d\isactrlsub e\isactrlsub l{\isacharbrackleft}{\kern0pt}symmetric{\isacharbrackright}{\kern0pt}{\isacharbrackright}{\kern0pt}\isanewline}%
\SNIP{lemmas:cps23-106}{%
\ \ \ \ cp{\isacharunderscore}{\kern0pt}StrictRefEq\isactrlsub O\isactrlsub b\isactrlsub j\isactrlsub e\isactrlsub c\isactrlsub t{\isacharbrackleft}{\kern0pt}of\ {\isachardoublequoteopen}x{\isacharcolon}{\kern0pt}{\isacharcolon}{\kern0pt}Namespace{\isachardoublequoteclose}\ {\isachardoublequoteopen}y{\isacharcolon}{\kern0pt}{\isacharcolon}{\kern0pt}Namespace{\isachardoublequoteclose}\ {\isachardoublequoteopen}{\isasymtau}{\isacharcolon}{\kern0pt}{\isacharcolon}{\kern0pt}{\isasymAA}\ st{\isachardoublequoteclose}{\isacharcomma}{\kern0pt}\isanewline}%
\SNIP{lemmas:cps23-107}{%
\ \ \ \ \ \ \ \ \ \ \ \ \ \ \ \ \ \ \ \ simplified\ StrictRefEq\isactrlsub O\isactrlsub b\isactrlsub j\isactrlsub e\isactrlsub c\isactrlsub t\isactrlsub {\isacharunderscore}{\kern0pt}\isactrlsub N\isactrlsub a\isactrlsub m\isactrlsub e\isactrlsub s\isactrlsub p\isactrlsub a\isactrlsub c\isactrlsub e{\isacharbrackleft}{\kern0pt}symmetric{\isacharbrackright}{\kern0pt}{\isacharbrackright}{\kern0pt}\isanewline}%
\SNIP{lemmas:cps23-108}{%
\ \ \ \ cp{\isacharunderscore}{\kern0pt}intro{\isacharparenleft}{\kern0pt}{\isadigit{9}}{\isacharparenright}{\kern0pt}\ {\isacharbrackleft}{\kern0pt}of\ {\isachardoublequoteopen}C{\isacharcolon}{\kern0pt}{\isacharcolon}{\kern0pt}Namespace\ {\isasymRightarrow}\ Namespace{\isachardoublequoteclose}\ {\isachardoublequoteopen}D{\isacharcolon}{\kern0pt}{\isacharcolon}{\kern0pt}Namespace\ {\isasymRightarrow}\ Namespace{\isachardoublequoteclose}{\isacharcomma}{\kern0pt}\isanewline}%
\SNIP{lemmas:cps23-109}{%
\ \ \ \ \ \ \ \ \ \ \ \ \ \ \ \ \ \ \ \ simplified\ StrictRefEq\isactrlsub O\isactrlsub b\isactrlsub j\isactrlsub e\isactrlsub c\isactrlsub t\isactrlsub {\isacharunderscore}{\kern0pt}\isactrlsub N\isactrlsub a\isactrlsub m\isactrlsub e\isactrlsub s\isactrlsub p\isactrlsub a\isactrlsub c\isactrlsub e{\isacharbrackleft}{\kern0pt}symmetric{\isacharbrackright}{\kern0pt}\ {\isacharbrackright}{\kern0pt}\isanewline}%
\SNIP{lemmas:cps23-110}{%
\ \ \ \ StrictRefEq\isactrlsub O\isactrlsub b\isactrlsub j\isactrlsub e\isactrlsub c\isactrlsub t{\isacharunderscore}{\kern0pt}def\ \ \ \ \ {\isacharbrackleft}{\kern0pt}of\ {\isachardoublequoteopen}x{\isacharcolon}{\kern0pt}{\isacharcolon}{\kern0pt}Namespace{\isachardoublequoteclose}\ {\isachardoublequoteopen}y{\isacharcolon}{\kern0pt}{\isacharcolon}{\kern0pt}Namespace{\isachardoublequoteclose}{\isacharcomma}{\kern0pt}\isanewline}%
\SNIP{lemmas:cps23-111}{%
\ \ \ \ \ \ \ \ \ \ \ \ \ \ \ \ \ \ \ \ simplified\ StrictRefEq\isactrlsub O\isactrlsub b\isactrlsub j\isactrlsub e\isactrlsub c\isactrlsub t\isactrlsub {\isacharunderscore}{\kern0pt}\isactrlsub N\isactrlsub a\isactrlsub m\isactrlsub e\isactrlsub s\isactrlsub p\isactrlsub a\isactrlsub c\isactrlsub e{\isacharbrackleft}{\kern0pt}symmetric{\isacharbrackright}{\kern0pt}{\isacharbrackright}{\kern0pt}\isanewline}%
\SNIP{lemmas:cps23-112}{%
\ \ \ \ StrictRefEq\isactrlsub O\isactrlsub b\isactrlsub j\isactrlsub e\isactrlsub c\isactrlsub t{\isacharunderscore}{\kern0pt}defargs\ {\isacharbrackleft}{\kern0pt}of\ {\isacharunderscore}{\kern0pt}\ {\isachardoublequoteopen}x{\isacharcolon}{\kern0pt}{\isacharcolon}{\kern0pt}Namespace{\isachardoublequoteclose}\ {\isachardoublequoteopen}y{\isacharcolon}{\kern0pt}{\isacharcolon}{\kern0pt}Namespace{\isachardoublequoteclose}{\isacharcomma}{\kern0pt}\isanewline}%
\SNIP{lemmas:cps23-113}{%
\ \ \ \ \ \ \ \ \ \ \ \ \ \ \ \ \ \ \ \ simplified\ StrictRefEq\isactrlsub O\isactrlsub b\isactrlsub j\isactrlsub e\isactrlsub c\isactrlsub t\isactrlsub {\isacharunderscore}{\kern0pt}\isactrlsub N\isactrlsub a\isactrlsub m\isactrlsub e\isactrlsub s\isactrlsub p\isactrlsub a\isactrlsub c\isactrlsub e{\isacharbrackleft}{\kern0pt}symmetric{\isacharbrackright}{\kern0pt}{\isacharbrackright}{\kern0pt}\isanewline}%
\SNIP{lemmas:cps23-114}{%
\ \ \ \ StrictRefEq\isactrlsub O\isactrlsub b\isactrlsub j\isactrlsub e\isactrlsub c\isactrlsub t{\isacharunderscore}{\kern0pt}strict{\isadigit{1}}\ {\isacharbrackleft}{\kern0pt}of\ {\isachardoublequoteopen}x{\isacharcolon}{\kern0pt}{\isacharcolon}{\kern0pt}Namespace{\isachardoublequoteclose}{\isacharcomma}{\kern0pt}\ simplified\ StrictRefEq\isactrlsub O\isactrlsub b\isactrlsub j\isactrlsub e\isactrlsub c\isactrlsub t\isactrlsub {\isacharunderscore}{\kern0pt}\isactrlsub N\isactrlsub a\isactrlsub m\isactrlsub e\isactrlsub s\isactrlsub p\isactrlsub a\isactrlsub c\isactrlsub e{\isacharbrackleft}{\kern0pt}symmetric{\isacharbrackright}{\kern0pt}{\isacharbrackright}{\kern0pt}\isanewline}%
\SNIP{lemmas:cps23-115}{%
\ \ \ \ StrictRefEq\isactrlsub O\isactrlsub b\isactrlsub j\isactrlsub e\isactrlsub c\isactrlsub t{\isacharunderscore}{\kern0pt}strict{\isadigit{2}}\ {\isacharbrackleft}{\kern0pt}of\ {\isachardoublequoteopen}x{\isacharcolon}{\kern0pt}{\isacharcolon}{\kern0pt}Namespace{\isachardoublequoteclose}{\isacharcomma}{\kern0pt}\ simplified\ StrictRefEq\isactrlsub O\isactrlsub b\isactrlsub j\isactrlsub e\isactrlsub c\isactrlsub t\isactrlsub {\isacharunderscore}{\kern0pt}\isactrlsub N\isactrlsub a\isactrlsub m\isactrlsub e\isactrlsub s\isactrlsub p\isactrlsub a\isactrlsub c\isactrlsub e{\isacharbrackleft}{\kern0pt}symmetric{\isacharbrackright}{\kern0pt}{\isacharbrackright}{\kern0pt}\isanewline}%
\SNIP{lemmas:cps23-116}{%
\ \ \ \ cp{\isacharunderscore}{\kern0pt}StrictRefEq\isactrlsub O\isactrlsub b\isactrlsub j\isactrlsub e\isactrlsub c\isactrlsub t{\isacharbrackleft}{\kern0pt}of\ {\isachardoublequoteopen}x{\isacharcolon}{\kern0pt}{\isacharcolon}{\kern0pt}Namespace{\isachardoublequoteclose}\ {\isachardoublequoteopen}y{\isacharcolon}{\kern0pt}{\isacharcolon}{\kern0pt}Namespace{\isachardoublequoteclose}\ {\isachardoublequoteopen}{\isasymtau}{\isacharcolon}{\kern0pt}{\isacharcolon}{\kern0pt}{\isasymAA}\ st{\isachardoublequoteclose}{\isacharcomma}{\kern0pt}\isanewline}%
\SNIP{lemmas:cps23-117}{%
\ \ \ \ \ \ \ \ \ \ \ \ \ \ \ \ \ \ \ \ simplified\ StrictRefEq\isactrlsub O\isactrlsub b\isactrlsub j\isactrlsub e\isactrlsub c\isactrlsub t\isactrlsub {\isacharunderscore}{\kern0pt}\isactrlsub N\isactrlsub a\isactrlsub m\isactrlsub e\isactrlsub s\isactrlsub p\isactrlsub a\isactrlsub c\isactrlsub e{\isacharbrackleft}{\kern0pt}symmetric{\isacharbrackright}{\kern0pt}{\isacharbrackright}{\kern0pt}\isanewline}%
\SNIP{lemmas:cps23-118}{%
\ \ \ \ cp{\isacharunderscore}{\kern0pt}StrictRefEq\isactrlsub O\isactrlsub b\isactrlsub j\isactrlsub e\isactrlsub c\isactrlsub t{\isacharbrackleft}{\kern0pt}of\ {\isachardoublequoteopen}x{\isacharcolon}{\kern0pt}{\isacharcolon}{\kern0pt}Parameter{\isachardoublequoteclose}\ {\isachardoublequoteopen}y{\isacharcolon}{\kern0pt}{\isacharcolon}{\kern0pt}Parameter{\isachardoublequoteclose}\ {\isachardoublequoteopen}{\isasymtau}{\isacharcolon}{\kern0pt}{\isacharcolon}{\kern0pt}{\isasymAA}\ st{\isachardoublequoteclose}{\isacharcomma}{\kern0pt}\isanewline}%
\SNIP{lemmas:cps23-119}{%
\ \ \ \ \ \ \ \ \ \ \ \ \ \ \ \ \ \ \ \ simplified\ StrictRefEq\isactrlsub O\isactrlsub b\isactrlsub j\isactrlsub e\isactrlsub c\isactrlsub t\isactrlsub {\isacharunderscore}{\kern0pt}\isactrlsub P\isactrlsub a\isactrlsub r\isactrlsub a\isactrlsub m\isactrlsub e\isactrlsub t\isactrlsub e\isactrlsub r{\isacharbrackleft}{\kern0pt}symmetric{\isacharbrackright}{\kern0pt}{\isacharbrackright}{\kern0pt}\isanewline}%
\SNIP{lemmas:cps23-120}{%
\ \ \ \ cp{\isacharunderscore}{\kern0pt}intro{\isacharparenleft}{\kern0pt}{\isadigit{9}}{\isacharparenright}{\kern0pt}\ {\isacharbrackleft}{\kern0pt}of\ {\isachardoublequoteopen}C{\isacharcolon}{\kern0pt}{\isacharcolon}{\kern0pt}Parameter\ {\isasymRightarrow}\ Parameter{\isachardoublequoteclose}\ {\isachardoublequoteopen}D{\isacharcolon}{\kern0pt}{\isacharcolon}{\kern0pt}Parameter\ {\isasymRightarrow}\ Parameter{\isachardoublequoteclose}{\isacharcomma}{\kern0pt}\isanewline}%
\SNIP{lemmas:cps23-121}{%
\ \ \ \ \ \ \ \ \ \ \ \ \ \ \ \ \ \ \ \ simplified\ StrictRefEq\isactrlsub O\isactrlsub b\isactrlsub j\isactrlsub e\isactrlsub c\isactrlsub t\isactrlsub {\isacharunderscore}{\kern0pt}\isactrlsub P\isactrlsub a\isactrlsub r\isactrlsub a\isactrlsub m\isactrlsub e\isactrlsub t\isactrlsub e\isactrlsub r{\isacharbrackleft}{\kern0pt}symmetric{\isacharbrackright}{\kern0pt}\ {\isacharbrackright}{\kern0pt}\isanewline}%
\SNIP{lemmas:cps23-122}{%
\ \ \ \ StrictRefEq\isactrlsub O\isactrlsub b\isactrlsub j\isactrlsub e\isactrlsub c\isactrlsub t{\isacharunderscore}{\kern0pt}def\ \ \ \ \ {\isacharbrackleft}{\kern0pt}of\ {\isachardoublequoteopen}x{\isacharcolon}{\kern0pt}{\isacharcolon}{\kern0pt}Parameter{\isachardoublequoteclose}\ {\isachardoublequoteopen}y{\isacharcolon}{\kern0pt}{\isacharcolon}{\kern0pt}Parameter{\isachardoublequoteclose}{\isacharcomma}{\kern0pt}\isanewline}%
\SNIP{lemmas:cps23-123}{%
\ \ \ \ \ \ \ \ \ \ \ \ \ \ \ \ \ \ \ \ simplified\ StrictRefEq\isactrlsub O\isactrlsub b\isactrlsub j\isactrlsub e\isactrlsub c\isactrlsub t\isactrlsub {\isacharunderscore}{\kern0pt}\isactrlsub P\isactrlsub a\isactrlsub r\isactrlsub a\isactrlsub m\isactrlsub e\isactrlsub t\isactrlsub e\isactrlsub r{\isacharbrackleft}{\kern0pt}symmetric{\isacharbrackright}{\kern0pt}{\isacharbrackright}{\kern0pt}\isanewline}%
\SNIP{lemmas:cps23-124}{%
\ \ \ \ StrictRefEq\isactrlsub O\isactrlsub b\isactrlsub j\isactrlsub e\isactrlsub c\isactrlsub t{\isacharunderscore}{\kern0pt}defargs\ {\isacharbrackleft}{\kern0pt}of\ {\isacharunderscore}{\kern0pt}\ {\isachardoublequoteopen}x{\isacharcolon}{\kern0pt}{\isacharcolon}{\kern0pt}Parameter{\isachardoublequoteclose}\ {\isachardoublequoteopen}y{\isacharcolon}{\kern0pt}{\isacharcolon}{\kern0pt}Parameter{\isachardoublequoteclose}{\isacharcomma}{\kern0pt}\isanewline}%
\SNIP{lemmas:cps23-125}{%
\ \ \ \ \ \ \ \ \ \ \ \ \ \ \ \ \ \ \ \ simplified\ StrictRefEq\isactrlsub O\isactrlsub b\isactrlsub j\isactrlsub e\isactrlsub c\isactrlsub t\isactrlsub {\isacharunderscore}{\kern0pt}\isactrlsub P\isactrlsub a\isactrlsub r\isactrlsub a\isactrlsub m\isactrlsub e\isactrlsub t\isactrlsub e\isactrlsub r{\isacharbrackleft}{\kern0pt}symmetric{\isacharbrackright}{\kern0pt}{\isacharbrackright}{\kern0pt}\isanewline}%
\SNIP{lemmas:cps23-126}{%
\ \ \ \ StrictRefEq\isactrlsub O\isactrlsub b\isactrlsub j\isactrlsub e\isactrlsub c\isactrlsub t{\isacharunderscore}{\kern0pt}strict{\isadigit{1}}\ {\isacharbrackleft}{\kern0pt}of\ {\isachardoublequoteopen}x{\isacharcolon}{\kern0pt}{\isacharcolon}{\kern0pt}Parameter{\isachardoublequoteclose}{\isacharcomma}{\kern0pt}\ simplified\ StrictRefEq\isactrlsub O\isactrlsub b\isactrlsub j\isactrlsub e\isactrlsub c\isactrlsub t\isactrlsub {\isacharunderscore}{\kern0pt}\isactrlsub P\isactrlsub a\isactrlsub r\isactrlsub a\isactrlsub m\isactrlsub e\isactrlsub t\isactrlsub e\isactrlsub r{\isacharbrackleft}{\kern0pt}symmetric{\isacharbrackright}{\kern0pt}{\isacharbrackright}{\kern0pt}\isanewline}%
\SNIP{lemmas:cps23-127}{%
\ \ \ \ StrictRefEq\isactrlsub O\isactrlsub b\isactrlsub j\isactrlsub e\isactrlsub c\isactrlsub t{\isacharunderscore}{\kern0pt}strict{\isadigit{2}}\ {\isacharbrackleft}{\kern0pt}of\ {\isachardoublequoteopen}x{\isacharcolon}{\kern0pt}{\isacharcolon}{\kern0pt}Parameter{\isachardoublequoteclose}{\isacharcomma}{\kern0pt}\ simplified\ StrictRefEq\isactrlsub O\isactrlsub b\isactrlsub j\isactrlsub e\isactrlsub c\isactrlsub t\isactrlsub {\isacharunderscore}{\kern0pt}\isactrlsub P\isactrlsub a\isactrlsub r\isactrlsub a\isactrlsub m\isactrlsub e\isactrlsub t\isactrlsub e\isactrlsub r{\isacharbrackleft}{\kern0pt}symmetric{\isacharbrackright}{\kern0pt}{\isacharbrackright}{\kern0pt}\isanewline}%
\SNIP{lemmas:cps23-128}{%
\ \ \ \ cp{\isacharunderscore}{\kern0pt}StrictRefEq\isactrlsub O\isactrlsub b\isactrlsub j\isactrlsub e\isactrlsub c\isactrlsub t{\isacharbrackleft}{\kern0pt}of\ {\isachardoublequoteopen}x{\isacharcolon}{\kern0pt}{\isacharcolon}{\kern0pt}Parameter{\isachardoublequoteclose}\ {\isachardoublequoteopen}y{\isacharcolon}{\kern0pt}{\isacharcolon}{\kern0pt}Parameter{\isachardoublequoteclose}\ {\isachardoublequoteopen}{\isasymtau}{\isacharcolon}{\kern0pt}{\isacharcolon}{\kern0pt}{\isasymAA}\ st{\isachardoublequoteclose}{\isacharcomma}{\kern0pt}\isanewline}%
\SNIP{lemmas:cps23-129}{%
\ \ \ \ \ \ \ \ \ \ \ \ \ \ \ \ \ \ \ \ simplified\ StrictRefEq\isactrlsub O\isactrlsub b\isactrlsub j\isactrlsub e\isactrlsub c\isactrlsub t\isactrlsub {\isacharunderscore}{\kern0pt}\isactrlsub P\isactrlsub a\isactrlsub r\isactrlsub a\isactrlsub m\isactrlsub e\isactrlsub t\isactrlsub e\isactrlsub r{\isacharbrackleft}{\kern0pt}symmetric{\isacharbrackright}{\kern0pt}{\isacharbrackright}{\kern0pt}\isanewline}%
\SNIP{lemmas:cps23-130}{%
\ \ \ \ cp{\isacharunderscore}{\kern0pt}StrictRefEq\isactrlsub O\isactrlsub b\isactrlsub j\isactrlsub e\isactrlsub c\isactrlsub t{\isacharbrackleft}{\kern0pt}of\ {\isachardoublequoteopen}x{\isacharcolon}{\kern0pt}{\isacharcolon}{\kern0pt}NumericParameter{\isachardoublequoteclose}\ {\isachardoublequoteopen}y{\isacharcolon}{\kern0pt}{\isacharcolon}{\kern0pt}NumericParameter{\isachardoublequoteclose}\ {\isachardoublequoteopen}{\isasymtau}{\isacharcolon}{\kern0pt}{\isacharcolon}{\kern0pt}{\isasymAA}\ st{\isachardoublequoteclose}{\isacharcomma}{\kern0pt}\isanewline}%
\SNIP{lemmas:cps23-131}{%
\ \ \ \ \ \ \ \ \ \ \ \ \ \ \ \ \ \ \ \ simplified\ StrictRefEq\isactrlsub O\isactrlsub b\isactrlsub j\isactrlsub e\isactrlsub c\isactrlsub t\isactrlsub {\isacharunderscore}{\kern0pt}\isactrlsub N\isactrlsub u\isactrlsub m\isactrlsub e\isactrlsub r\isactrlsub i\isactrlsub c\isactrlsub P\isactrlsub a\isactrlsub r\isactrlsub a\isactrlsub m\isactrlsub e\isactrlsub t\isactrlsub e\isactrlsub r{\isacharbrackleft}{\kern0pt}symmetric{\isacharbrackright}{\kern0pt}{\isacharbrackright}{\kern0pt}\isanewline}%
\SNIP{lemmas:cps23-132}{%
\ \ \ \ cp{\isacharunderscore}{\kern0pt}intro{\isacharparenleft}{\kern0pt}{\isadigit{9}}{\isacharparenright}{\kern0pt}\ {\isacharbrackleft}{\kern0pt}of\ {\isachardoublequoteopen}C{\isacharcolon}{\kern0pt}{\isacharcolon}{\kern0pt}NumericParameter\ {\isasymRightarrow}\ NumericParameter{\isachardoublequoteclose}\isanewline}%
\SNIP{lemmas:cps23-133}{%
\ \ \ \ \ \ \ \ \ \ \ \ \ \ \ \ \ \ \ \ {\isachardoublequoteopen}D{\isacharcolon}{\kern0pt}{\isacharcolon}{\kern0pt}NumericParameter\ {\isasymRightarrow}\ NumericParameter{\isachardoublequoteclose}{\isacharcomma}{\kern0pt}\isanewline}%
\SNIP{lemmas:cps23-134}{%
\ \ \ \ \ \ \ \ \ \ \ \ \ \ \ \ \ \ \ \ simplified\ StrictRefEq\isactrlsub O\isactrlsub b\isactrlsub j\isactrlsub e\isactrlsub c\isactrlsub t\isactrlsub {\isacharunderscore}{\kern0pt}\isactrlsub N\isactrlsub u\isactrlsub m\isactrlsub e\isactrlsub r\isactrlsub i\isactrlsub c\isactrlsub P\isactrlsub a\isactrlsub r\isactrlsub a\isactrlsub m\isactrlsub e\isactrlsub t\isactrlsub e\isactrlsub r{\isacharbrackleft}{\kern0pt}symmetric{\isacharbrackright}{\kern0pt}\ {\isacharbrackright}{\kern0pt}\isanewline}%
\SNIP{lemmas:cps23-135}{%
\ \ \ \ StrictRefEq\isactrlsub O\isactrlsub b\isactrlsub j\isactrlsub e\isactrlsub c\isactrlsub t{\isacharunderscore}{\kern0pt}def\ \ \ \ \ {\isacharbrackleft}{\kern0pt}of\ {\isachardoublequoteopen}x{\isacharcolon}{\kern0pt}{\isacharcolon}{\kern0pt}NumericParameter{\isachardoublequoteclose}\ {\isachardoublequoteopen}y{\isacharcolon}{\kern0pt}{\isacharcolon}{\kern0pt}NumericParameter{\isachardoublequoteclose}{\isacharcomma}{\kern0pt}\isanewline}%
\SNIP{lemmas:cps23-136}{%
\ \ \ \ \ \ \ \ \ \ \ \ \ \ \ \ \ \ \ \ simplified\ StrictRefEq\isactrlsub O\isactrlsub b\isactrlsub j\isactrlsub e\isactrlsub c\isactrlsub t\isactrlsub {\isacharunderscore}{\kern0pt}\isactrlsub N\isactrlsub u\isactrlsub m\isactrlsub e\isactrlsub r\isactrlsub i\isactrlsub c\isactrlsub P\isactrlsub a\isactrlsub r\isactrlsub a\isactrlsub m\isactrlsub e\isactrlsub t\isactrlsub e\isactrlsub r{\isacharbrackleft}{\kern0pt}symmetric{\isacharbrackright}{\kern0pt}{\isacharbrackright}{\kern0pt}\isanewline}%
\SNIP{lemmas:cps23-137}{%
\ \ \ \ StrictRefEq\isactrlsub O\isactrlsub b\isactrlsub j\isactrlsub e\isactrlsub c\isactrlsub t{\isacharunderscore}{\kern0pt}defargs\ {\isacharbrackleft}{\kern0pt}of\ {\isacharunderscore}{\kern0pt}\ {\isachardoublequoteopen}x{\isacharcolon}{\kern0pt}{\isacharcolon}{\kern0pt}NumericParameter{\isachardoublequoteclose}\ {\isachardoublequoteopen}y{\isacharcolon}{\kern0pt}{\isacharcolon}{\kern0pt}NumericParameter{\isachardoublequoteclose}{\isacharcomma}{\kern0pt}\isanewline}%
\SNIP{lemmas:cps23-138}{%
\ \ \ \ \ \ \ \ \ \ \ \ \ \ \ \ \ \ \ \ simplified\ StrictRefEq\isactrlsub O\isactrlsub b\isactrlsub j\isactrlsub e\isactrlsub c\isactrlsub t\isactrlsub {\isacharunderscore}{\kern0pt}\isactrlsub N\isactrlsub u\isactrlsub m\isactrlsub e\isactrlsub r\isactrlsub i\isactrlsub c\isactrlsub P\isactrlsub a\isactrlsub r\isactrlsub a\isactrlsub m\isactrlsub e\isactrlsub t\isactrlsub e\isactrlsub r{\isacharbrackleft}{\kern0pt}symmetric{\isacharbrackright}{\kern0pt}{\isacharbrackright}{\kern0pt}\isanewline}%
\SNIP{lemmas:cps23-139}{%
\ \ \ \ StrictRefEq\isactrlsub O\isactrlsub b\isactrlsub j\isactrlsub e\isactrlsub c\isactrlsub t{\isacharunderscore}{\kern0pt}strict{\isadigit{1}}\ {\isacharbrackleft}{\kern0pt}of\ {\isachardoublequoteopen}x{\isacharcolon}{\kern0pt}{\isacharcolon}{\kern0pt}NumericParameter{\isachardoublequoteclose}{\isacharcomma}{\kern0pt}\isanewline}%
\SNIP{lemmas:cps23-140}{%
\ \ \ \ \ \ \ \ \ \ \ \ \ \ \ \ \ \ \ \ simplified\ StrictRefEq\isactrlsub O\isactrlsub b\isactrlsub j\isactrlsub e\isactrlsub c\isactrlsub t\isactrlsub {\isacharunderscore}{\kern0pt}\isactrlsub N\isactrlsub u\isactrlsub m\isactrlsub e\isactrlsub r\isactrlsub i\isactrlsub c\isactrlsub P\isactrlsub a\isactrlsub r\isactrlsub a\isactrlsub m\isactrlsub e\isactrlsub t\isactrlsub e\isactrlsub r{\isacharbrackleft}{\kern0pt}symmetric{\isacharbrackright}{\kern0pt}{\isacharbrackright}{\kern0pt}\isanewline}%
\SNIP{lemmas:cps23-141}{%
\ \ \ \ StrictRefEq\isactrlsub O\isactrlsub b\isactrlsub j\isactrlsub e\isactrlsub c\isactrlsub t{\isacharunderscore}{\kern0pt}strict{\isadigit{2}}\ {\isacharbrackleft}{\kern0pt}of\ {\isachardoublequoteopen}x{\isacharcolon}{\kern0pt}{\isacharcolon}{\kern0pt}NumericParameter{\isachardoublequoteclose}{\isacharcomma}{\kern0pt}\isanewline}%
\SNIP{lemmas:cps23-142}{%
\ \ \ \ \ \ \ \ \ \ \ \ \ \ \ \ \ \ \ \ simplified\ StrictRefEq\isactrlsub O\isactrlsub b\isactrlsub j\isactrlsub e\isactrlsub c\isactrlsub t\isactrlsub {\isacharunderscore}{\kern0pt}\isactrlsub N\isactrlsub u\isactrlsub m\isactrlsub e\isactrlsub r\isactrlsub i\isactrlsub c\isactrlsub P\isactrlsub a\isactrlsub r\isactrlsub a\isactrlsub m\isactrlsub e\isactrlsub t\isactrlsub e\isactrlsub r{\isacharbrackleft}{\kern0pt}symmetric{\isacharbrackright}{\kern0pt}{\isacharbrackright}{\kern0pt}\isanewline}%
\SNIP{lemmas:cps23-143}{%
\ \ \ \ cp{\isacharunderscore}{\kern0pt}StrictRefEq\isactrlsub O\isactrlsub b\isactrlsub j\isactrlsub e\isactrlsub c\isactrlsub t{\isacharbrackleft}{\kern0pt}of\ {\isachardoublequoteopen}x{\isacharcolon}{\kern0pt}{\isacharcolon}{\kern0pt}NumericParameter{\isachardoublequoteclose}\ {\isachardoublequoteopen}y{\isacharcolon}{\kern0pt}{\isacharcolon}{\kern0pt}NumericParameter{\isachardoublequoteclose}\ {\isachardoublequoteopen}{\isasymtau}{\isacharcolon}{\kern0pt}{\isacharcolon}{\kern0pt}{\isasymAA}\ st{\isachardoublequoteclose}{\isacharcomma}{\kern0pt}\isanewline}%
\SNIP{lemmas:cps23-144}{%
\ \ \ \ \ \ \ \ \ \ \ \ \ \ \ \ \ \ \ \ simplified\ StrictRefEq\isactrlsub O\isactrlsub b\isactrlsub j\isactrlsub e\isactrlsub c\isactrlsub t\isactrlsub {\isacharunderscore}{\kern0pt}\isactrlsub N\isactrlsub u\isactrlsub m\isactrlsub e\isactrlsub r\isactrlsub i\isactrlsub c\isactrlsub P\isactrlsub a\isactrlsub r\isactrlsub a\isactrlsub m\isactrlsub e\isactrlsub t\isactrlsub e\isactrlsub r{\isacharbrackleft}{\kern0pt}symmetric{\isacharbrackright}{\kern0pt}{\isacharbrackright}{\kern0pt}\isanewline}%
\SNIP{lemmas:cps23-145}{%
\ \ \ \ cp{\isacharunderscore}{\kern0pt}StrictRefEq\isactrlsub O\isactrlsub b\isactrlsub j\isactrlsub e\isactrlsub c\isactrlsub t{\isacharbrackleft}{\kern0pt}of\ {\isachardoublequoteopen}x{\isacharcolon}{\kern0pt}{\isacharcolon}{\kern0pt}StringParameter{\isachardoublequoteclose}\ {\isachardoublequoteopen}y{\isacharcolon}{\kern0pt}{\isacharcolon}{\kern0pt}StringParameter{\isachardoublequoteclose}\ {\isachardoublequoteopen}{\isasymtau}{\isacharcolon}{\kern0pt}{\isacharcolon}{\kern0pt}{\isasymAA}\ st{\isachardoublequoteclose}{\isacharcomma}{\kern0pt}\isanewline}%
\SNIP{lemmas:cps23-146}{%
\ \ \ \ \ \ \ \ \ \ \ \ \ \ \ \ \ \ \ \ simplified\ StrictRefEq\isactrlsub O\isactrlsub b\isactrlsub j\isactrlsub e\isactrlsub c\isactrlsub t\isactrlsub {\isacharunderscore}{\kern0pt}\isactrlsub S\isactrlsub t\isactrlsub r\isactrlsub i\isactrlsub n\isactrlsub g\isactrlsub P\isactrlsub a\isactrlsub r\isactrlsub a\isactrlsub m\isactrlsub e\isactrlsub t\isactrlsub e\isactrlsub r{\isacharbrackleft}{\kern0pt}symmetric{\isacharbrackright}{\kern0pt}{\isacharbrackright}{\kern0pt}\isanewline}%
\SNIP{lemmas:cps23-147}{%
\ \ \ \ cp{\isacharunderscore}{\kern0pt}intro{\isacharparenleft}{\kern0pt}{\isadigit{9}}{\isacharparenright}{\kern0pt}\ {\isacharbrackleft}{\kern0pt}of\ {\isachardoublequoteopen}C{\isacharcolon}{\kern0pt}{\isacharcolon}{\kern0pt}StringParameter\ {\isasymRightarrow}\ StringParameter{\isachardoublequoteclose}\isanewline}%
\SNIP{lemmas:cps23-148}{%
\ \ \ \ \ \ \ \ \ \ \ \ \ \ \ \ \ \ \ \ {\isachardoublequoteopen}D{\isacharcolon}{\kern0pt}{\isacharcolon}{\kern0pt}StringParameter\ {\isasymRightarrow}\ StringParameter{\isachardoublequoteclose}{\isacharcomma}{\kern0pt}\isanewline}%
\SNIP{lemmas:cps23-149}{%
\ \ \ \ \ \ \ \ \ \ \ \ \ \ \ \ \ \ \ \ simplified\ StrictRefEq\isactrlsub O\isactrlsub b\isactrlsub j\isactrlsub e\isactrlsub c\isactrlsub t\isactrlsub {\isacharunderscore}{\kern0pt}\isactrlsub S\isactrlsub t\isactrlsub r\isactrlsub i\isactrlsub n\isactrlsub g\isactrlsub P\isactrlsub a\isactrlsub r\isactrlsub a\isactrlsub m\isactrlsub e\isactrlsub t\isactrlsub e\isactrlsub r{\isacharbrackleft}{\kern0pt}symmetric{\isacharbrackright}{\kern0pt}\ {\isacharbrackright}{\kern0pt}\isanewline}%
\SNIP{lemmas:cps23-150}{%
\ \ \ \ StrictRefEq\isactrlsub O\isactrlsub b\isactrlsub j\isactrlsub e\isactrlsub c\isactrlsub t{\isacharunderscore}{\kern0pt}def\ \ \ \ \ {\isacharbrackleft}{\kern0pt}of\ {\isachardoublequoteopen}x{\isacharcolon}{\kern0pt}{\isacharcolon}{\kern0pt}StringParameter{\isachardoublequoteclose}\ {\isachardoublequoteopen}y{\isacharcolon}{\kern0pt}{\isacharcolon}{\kern0pt}StringParameter{\isachardoublequoteclose}{\isacharcomma}{\kern0pt}\isanewline}%
\SNIP{lemmas:cps23-151}{%
\ \ \ \ \ \ \ \ \ \ \ \ \ \ \ \ \ \ \ \ simplified\ StrictRefEq\isactrlsub O\isactrlsub b\isactrlsub j\isactrlsub e\isactrlsub c\isactrlsub t\isactrlsub {\isacharunderscore}{\kern0pt}\isactrlsub S\isactrlsub t\isactrlsub r\isactrlsub i\isactrlsub n\isactrlsub g\isactrlsub P\isactrlsub a\isactrlsub r\isactrlsub a\isactrlsub m\isactrlsub e\isactrlsub t\isactrlsub e\isactrlsub r{\isacharbrackleft}{\kern0pt}symmetric{\isacharbrackright}{\kern0pt}{\isacharbrackright}{\kern0pt}\isanewline}%
\SNIP{lemmas:cps23-152}{%
\ \ \ \ StrictRefEq\isactrlsub O\isactrlsub b\isactrlsub j\isactrlsub e\isactrlsub c\isactrlsub t{\isacharunderscore}{\kern0pt}defargs\ {\isacharbrackleft}{\kern0pt}of\ {\isacharunderscore}{\kern0pt}\ {\isachardoublequoteopen}x{\isacharcolon}{\kern0pt}{\isacharcolon}{\kern0pt}StringParameter{\isachardoublequoteclose}\ {\isachardoublequoteopen}y{\isacharcolon}{\kern0pt}{\isacharcolon}{\kern0pt}StringParameter{\isachardoublequoteclose}{\isacharcomma}{\kern0pt}\isanewline}%
\SNIP{lemmas:cps23-153}{%
\ \ \ \ \ \ \ \ \ \ \ \ \ \ \ \ \ \ \ \ simplified\ StrictRefEq\isactrlsub O\isactrlsub b\isactrlsub j\isactrlsub e\isactrlsub c\isactrlsub t\isactrlsub {\isacharunderscore}{\kern0pt}\isactrlsub S\isactrlsub t\isactrlsub r\isactrlsub i\isactrlsub n\isactrlsub g\isactrlsub P\isactrlsub a\isactrlsub r\isactrlsub a\isactrlsub m\isactrlsub e\isactrlsub t\isactrlsub e\isactrlsub r{\isacharbrackleft}{\kern0pt}symmetric{\isacharbrackright}{\kern0pt}{\isacharbrackright}{\kern0pt}\isanewline}%
\SNIP{lemmas:cps23-154}{%
\ \ \ \ StrictRefEq\isactrlsub O\isactrlsub b\isactrlsub j\isactrlsub e\isactrlsub c\isactrlsub t{\isacharunderscore}{\kern0pt}strict{\isadigit{1}}\ {\isacharbrackleft}{\kern0pt}of\ {\isachardoublequoteopen}x{\isacharcolon}{\kern0pt}{\isacharcolon}{\kern0pt}StringParameter{\isachardoublequoteclose}{\isacharcomma}{\kern0pt}\isanewline}%
\SNIP{lemmas:cps23-155}{%
\ \ \ \ \ \ \ \ \ \ \ \ \ \ \ \ \ \ \ \ simplified\ StrictRefEq\isactrlsub O\isactrlsub b\isactrlsub j\isactrlsub e\isactrlsub c\isactrlsub t\isactrlsub {\isacharunderscore}{\kern0pt}\isactrlsub S\isactrlsub t\isactrlsub r\isactrlsub i\isactrlsub n\isactrlsub g\isactrlsub P\isactrlsub a\isactrlsub r\isactrlsub a\isactrlsub m\isactrlsub e\isactrlsub t\isactrlsub e\isactrlsub r{\isacharbrackleft}{\kern0pt}symmetric{\isacharbrackright}{\kern0pt}{\isacharbrackright}{\kern0pt}\isanewline}%
\SNIP{lemmas:cps23-156}{%
\ \ \ \ StrictRefEq\isactrlsub O\isactrlsub b\isactrlsub j\isactrlsub e\isactrlsub c\isactrlsub t{\isacharunderscore}{\kern0pt}strict{\isadigit{2}}\ {\isacharbrackleft}{\kern0pt}of\ {\isachardoublequoteopen}x{\isacharcolon}{\kern0pt}{\isacharcolon}{\kern0pt}StringParameter{\isachardoublequoteclose}{\isacharcomma}{\kern0pt}\isanewline}%
\SNIP{lemmas:cps23-157}{%
\ \ \ \ \ \ \ \ \ \ \ \ \ \ \ \ \ \ \ \ simplified\ StrictRefEq\isactrlsub O\isactrlsub b\isactrlsub j\isactrlsub e\isactrlsub c\isactrlsub t\isactrlsub {\isacharunderscore}{\kern0pt}\isactrlsub S\isactrlsub t\isactrlsub r\isactrlsub i\isactrlsub n\isactrlsub g\isactrlsub P\isactrlsub a\isactrlsub r\isactrlsub a\isactrlsub m\isactrlsub e\isactrlsub t\isactrlsub e\isactrlsub r{\isacharbrackleft}{\kern0pt}symmetric{\isacharbrackright}{\kern0pt}{\isacharbrackright}{\kern0pt}\isanewline}%
\SNIP{lemmas:cps23-158}{%
\ \ \ \ cp{\isacharunderscore}{\kern0pt}StrictRefEq\isactrlsub O\isactrlsub b\isactrlsub j\isactrlsub e\isactrlsub c\isactrlsub t{\isacharbrackleft}{\kern0pt}of\ {\isachardoublequoteopen}x{\isacharcolon}{\kern0pt}{\isacharcolon}{\kern0pt}StringParameter{\isachardoublequoteclose}\ {\isachardoublequoteopen}y{\isacharcolon}{\kern0pt}{\isacharcolon}{\kern0pt}StringParameter{\isachardoublequoteclose}\ {\isachardoublequoteopen}{\isasymtau}{\isacharcolon}{\kern0pt}{\isacharcolon}{\kern0pt}{\isasymAA}\ st{\isachardoublequoteclose}{\isacharcomma}{\kern0pt}\isanewline}%
\SNIP{lemmas:cps23-159}{%
\ \ \ \ \ \ \ \ \ \ \ \ \ \ \ \ \ \ \ \ simplified\ StrictRefEq\isactrlsub O\isactrlsub b\isactrlsub j\isactrlsub e\isactrlsub c\isactrlsub t\isactrlsub {\isacharunderscore}{\kern0pt}\isactrlsub S\isactrlsub t\isactrlsub r\isactrlsub i\isactrlsub n\isactrlsub g\isactrlsub P\isactrlsub a\isactrlsub r\isactrlsub a\isactrlsub m\isactrlsub e\isactrlsub t\isactrlsub e\isactrlsub r{\isacharbrackleft}{\kern0pt}symmetric{\isacharbrackright}{\kern0pt}{\isacharbrackright}{\kern0pt}\isanewline}%
\SNIP{lemmas:cps23-160}{%
\ \ \ \ cp{\isacharunderscore}{\kern0pt}StrictRefEq\isactrlsub O\isactrlsub b\isactrlsub j\isactrlsub e\isactrlsub c\isactrlsub t{\isacharbrackleft}{\kern0pt}of\ {\isachardoublequoteopen}x{\isacharcolon}{\kern0pt}{\isacharcolon}{\kern0pt}BooleanParameter{\isachardoublequoteclose}\ {\isachardoublequoteopen}y{\isacharcolon}{\kern0pt}{\isacharcolon}{\kern0pt}BooleanParameter{\isachardoublequoteclose}\ {\isachardoublequoteopen}{\isasymtau}{\isacharcolon}{\kern0pt}{\isacharcolon}{\kern0pt}{\isasymAA}\ st{\isachardoublequoteclose}{\isacharcomma}{\kern0pt}\isanewline}%
\SNIP{lemmas:cps23-161}{%
\ \ \ \ \ \ \ \ \ \ \ \ \ \ \ \ \ \ \ \ simplified\ StrictRefEq\isactrlsub O\isactrlsub b\isactrlsub j\isactrlsub e\isactrlsub c\isactrlsub t\isactrlsub {\isacharunderscore}{\kern0pt}\isactrlsub B\isactrlsub o\isactrlsub o\isactrlsub l\isactrlsub e\isactrlsub a\isactrlsub n\isactrlsub P\isactrlsub a\isactrlsub r\isactrlsub a\isactrlsub m\isactrlsub e\isactrlsub t\isactrlsub e\isactrlsub r{\isacharbrackleft}{\kern0pt}symmetric{\isacharbrackright}{\kern0pt}{\isacharbrackright}{\kern0pt}\isanewline}%
\SNIP{lemmas:cps23-162}{%
\ \ \ \ cp{\isacharunderscore}{\kern0pt}intro{\isacharparenleft}{\kern0pt}{\isadigit{9}}{\isacharparenright}{\kern0pt}\ {\isacharbrackleft}{\kern0pt}of\ {\isachardoublequoteopen}C{\isacharcolon}{\kern0pt}{\isacharcolon}{\kern0pt}BooleanParameter\ {\isasymRightarrow}\ BooleanParameter{\isachardoublequoteclose}\isanewline}%
\SNIP{lemmas:cps23-163}{%
\ \ \ \ \ \ \ \ \ \ \ \ \ \ \ \ \ \ \ \ {\isachardoublequoteopen}D{\isacharcolon}{\kern0pt}{\isacharcolon}{\kern0pt}BooleanParameter\ {\isasymRightarrow}\ BooleanParameter{\isachardoublequoteclose}{\isacharcomma}{\kern0pt}\isanewline}%
\SNIP{lemmas:cps23-164}{%
\ \ \ \ \ \ \ \ \ \ \ \ \ \ \ \ \ \ \ \ simplified\ StrictRefEq\isactrlsub O\isactrlsub b\isactrlsub j\isactrlsub e\isactrlsub c\isactrlsub t\isactrlsub {\isacharunderscore}{\kern0pt}\isactrlsub B\isactrlsub o\isactrlsub o\isactrlsub l\isactrlsub e\isactrlsub a\isactrlsub n\isactrlsub P\isactrlsub a\isactrlsub r\isactrlsub a\isactrlsub m\isactrlsub e\isactrlsub t\isactrlsub e\isactrlsub r{\isacharbrackleft}{\kern0pt}symmetric{\isacharbrackright}{\kern0pt}\ {\isacharbrackright}{\kern0pt}\isanewline}%
\SNIP{lemmas:cps23-165}{%
\ \ \ \ StrictRefEq\isactrlsub O\isactrlsub b\isactrlsub j\isactrlsub e\isactrlsub c\isactrlsub t{\isacharunderscore}{\kern0pt}def\ \ \ \ \ {\isacharbrackleft}{\kern0pt}of\ {\isachardoublequoteopen}x{\isacharcolon}{\kern0pt}{\isacharcolon}{\kern0pt}BooleanParameter{\isachardoublequoteclose}\ {\isachardoublequoteopen}y{\isacharcolon}{\kern0pt}{\isacharcolon}{\kern0pt}BooleanParameter{\isachardoublequoteclose}{\isacharcomma}{\kern0pt}\isanewline}%
\SNIP{lemmas:cps23-166}{%
\ \ \ \ \ \ \ \ \ \ \ \ \ \ \ \ \ \ \ \ simplified\ StrictRefEq\isactrlsub O\isactrlsub b\isactrlsub j\isactrlsub e\isactrlsub c\isactrlsub t\isactrlsub {\isacharunderscore}{\kern0pt}\isactrlsub B\isactrlsub o\isactrlsub o\isactrlsub l\isactrlsub e\isactrlsub a\isactrlsub n\isactrlsub P\isactrlsub a\isactrlsub r\isactrlsub a\isactrlsub m\isactrlsub e\isactrlsub t\isactrlsub e\isactrlsub r{\isacharbrackleft}{\kern0pt}symmetric{\isacharbrackright}{\kern0pt}{\isacharbrackright}{\kern0pt}\isanewline}%
\SNIP{lemmas:cps23-167}{%
\ \ \ \ StrictRefEq\isactrlsub O\isactrlsub b\isactrlsub j\isactrlsub e\isactrlsub c\isactrlsub t{\isacharunderscore}{\kern0pt}defargs\ {\isacharbrackleft}{\kern0pt}of\ {\isacharunderscore}{\kern0pt}\ {\isachardoublequoteopen}x{\isacharcolon}{\kern0pt}{\isacharcolon}{\kern0pt}BooleanParameter{\isachardoublequoteclose}\ {\isachardoublequoteopen}y{\isacharcolon}{\kern0pt}{\isacharcolon}{\kern0pt}BooleanParameter{\isachardoublequoteclose}{\isacharcomma}{\kern0pt}\isanewline}%
\SNIP{lemmas:cps23-168}{%
\ \ \ \ \ \ \ \ \ \ \ \ \ \ \ \ \ \ \ \ simplified\ StrictRefEq\isactrlsub O\isactrlsub b\isactrlsub j\isactrlsub e\isactrlsub c\isactrlsub t\isactrlsub {\isacharunderscore}{\kern0pt}\isactrlsub B\isactrlsub o\isactrlsub o\isactrlsub l\isactrlsub e\isactrlsub a\isactrlsub n\isactrlsub P\isactrlsub a\isactrlsub r\isactrlsub a\isactrlsub m\isactrlsub e\isactrlsub t\isactrlsub e\isactrlsub r{\isacharbrackleft}{\kern0pt}symmetric{\isacharbrackright}{\kern0pt}{\isacharbrackright}{\kern0pt}\isanewline}%
\SNIP{lemmas:cps23-169}{%
\ \ \ \ StrictRefEq\isactrlsub O\isactrlsub b\isactrlsub j\isactrlsub e\isactrlsub c\isactrlsub t{\isacharunderscore}{\kern0pt}strict{\isadigit{1}}\ {\isacharbrackleft}{\kern0pt}of\ {\isachardoublequoteopen}x{\isacharcolon}{\kern0pt}{\isacharcolon}{\kern0pt}BooleanParameter{\isachardoublequoteclose}{\isacharcomma}{\kern0pt}\isanewline}%
\SNIP{lemmas:cps23-170}{%
\ \ \ \ \ \ \ \ \ \ \ \ \ \ \ \ \ \ \ \ simplified\ StrictRefEq\isactrlsub O\isactrlsub b\isactrlsub j\isactrlsub e\isactrlsub c\isactrlsub t\isactrlsub {\isacharunderscore}{\kern0pt}\isactrlsub B\isactrlsub o\isactrlsub o\isactrlsub l\isactrlsub e\isactrlsub a\isactrlsub n\isactrlsub P\isactrlsub a\isactrlsub r\isactrlsub a\isactrlsub m\isactrlsub e\isactrlsub t\isactrlsub e\isactrlsub r{\isacharbrackleft}{\kern0pt}symmetric{\isacharbrackright}{\kern0pt}{\isacharbrackright}{\kern0pt}\isanewline}%
\SNIP{lemmas:cps23-171}{%
\ \ \ \ StrictRefEq\isactrlsub O\isactrlsub b\isactrlsub j\isactrlsub e\isactrlsub c\isactrlsub t{\isacharunderscore}{\kern0pt}strict{\isadigit{2}}\ {\isacharbrackleft}{\kern0pt}of\ {\isachardoublequoteopen}x{\isacharcolon}{\kern0pt}{\isacharcolon}{\kern0pt}BooleanParameter{\isachardoublequoteclose}{\isacharcomma}{\kern0pt}\isanewline}%
\SNIP{lemmas:cps23-172}{%
\ \ \ \ \ \ \ \ \ \ \ \ \ \ \ \ \ \ \ \ simplified\ StrictRefEq\isactrlsub O\isactrlsub b\isactrlsub j\isactrlsub e\isactrlsub c\isactrlsub t\isactrlsub {\isacharunderscore}{\kern0pt}\isactrlsub B\isactrlsub o\isactrlsub o\isactrlsub l\isactrlsub e\isactrlsub a\isactrlsub n\isactrlsub P\isactrlsub a\isactrlsub r\isactrlsub a\isactrlsub m\isactrlsub e\isactrlsub t\isactrlsub e\isactrlsub r{\isacharbrackleft}{\kern0pt}symmetric{\isacharbrackright}{\kern0pt}{\isacharbrackright}{\kern0pt}\isanewline}%
\SNIP{lemmas:cps23-173}{%
\ \ \ \ cp{\isacharunderscore}{\kern0pt}StrictRefEq\isactrlsub O\isactrlsub b\isactrlsub j\isactrlsub e\isactrlsub c\isactrlsub t{\isacharbrackleft}{\kern0pt}of\ {\isachardoublequoteopen}x{\isacharcolon}{\kern0pt}{\isacharcolon}{\kern0pt}BooleanParameter{\isachardoublequoteclose}\ {\isachardoublequoteopen}y{\isacharcolon}{\kern0pt}{\isacharcolon}{\kern0pt}BooleanParameter{\isachardoublequoteclose}\ {\isachardoublequoteopen}{\isasymtau}{\isacharcolon}{\kern0pt}{\isacharcolon}{\kern0pt}{\isasymAA}\ st{\isachardoublequoteclose}{\isacharcomma}{\kern0pt}\isanewline}%
\SNIP{lemmas:cps23-174}{%
\ \ \ \ \ \ \ \ \ \ \ \ \ \ \ \ \ \ \ \ simplified\ StrictRefEq\isactrlsub O\isactrlsub b\isactrlsub j\isactrlsub e\isactrlsub c\isactrlsub t\isactrlsub {\isacharunderscore}{\kern0pt}\isactrlsub B\isactrlsub o\isactrlsub o\isactrlsub l\isactrlsub e\isactrlsub a\isactrlsub n\isactrlsub P\isactrlsub a\isactrlsub r\isactrlsub a\isactrlsub m\isactrlsub e\isactrlsub t\isactrlsub e\isactrlsub r{\isacharbrackleft}{\kern0pt}symmetric{\isacharbrackright}{\kern0pt}{\isacharbrackright}{\kern0pt}\isanewline}%
\SNIP{lemmas:cps23-175}{%
\ \ \isakeywordTWO{for}\ x\ y\ {\isasymtau}\ C\ D}%
\SNIP{lemma:--0}{%
\setisabellecontext{Brake{\isacharunderscore}{\kern0pt}System}%
\isakeywordONE{lemma}\isamarkupfalse%
{\isacharbrackleft}{\kern0pt}code{\isacharunderscore}{\kern0pt}unfold{\isacharbrackright}{\kern0pt}{\isacharcolon}{\kern0pt}\ {\isachardoublequoteopen}{\isacharparenleft}{\kern0pt}{\isacharparenleft}{\kern0pt}x{\isacharcolon}{\kern0pt}{\isacharcolon}{\kern0pt}BrakeSystem{\isacharparenright}{\kern0pt}\ {\isasymdoteq}\ y{\isacharparenright}{\kern0pt}\ {\isacharequal}{\kern0pt}\ StrictRefEq\isactrlsub O\isactrlsub b\isactrlsub j\isactrlsub e\isactrlsub c\isactrlsub t\ x\ y{\isachardoublequoteclose}\isadelimproof
\endisadelimproof
\isanewline}%
\SNIP{lemma:--1}{%
\isadelimproof
\ \ \endisadelimproof
\isatagproof
\isakeywordONE{by}\isamarkupfalse%
{\isacharparenleft}{\kern0pt}simp\ only{\isacharcolon}{\kern0pt}\ StrictRefEq\isactrlsub O\isactrlsub b\isactrlsub j\isactrlsub e\isactrlsub c\isactrlsub t\isactrlsub {\isacharunderscore}{\kern0pt}\isactrlsub B\isactrlsub r\isactrlsub a\isactrlsub k\isactrlsub e\isactrlsub S\isactrlsub y\isactrlsub s\isactrlsub t\isactrlsub e\isactrlsub m{\isacharparenright}{\kern0pt}\endisatagproof
\isadelimproof
\endisadelimproof
}%
\SNIP{lemma:--0}{%
\setisabellecontext{Brake{\isacharunderscore}{\kern0pt}System}%
\isakeywordONE{lemma}\isamarkupfalse%
{\isacharbrackleft}{\kern0pt}code{\isacharunderscore}{\kern0pt}unfold{\isacharbrackright}{\kern0pt}{\isacharcolon}{\kern0pt}\ {\isachardoublequoteopen}{\isacharparenleft}{\kern0pt}{\isacharparenleft}{\kern0pt}x{\isacharcolon}{\kern0pt}{\isacharcolon}{\kern0pt}BrakeComponent{\isacharparenright}{\kern0pt}\ {\isasymdoteq}\ y{\isacharparenright}{\kern0pt}\ {\isacharequal}{\kern0pt}\ StrictRefEq\isactrlsub O\isactrlsub b\isactrlsub j\isactrlsub e\isactrlsub c\isactrlsub t\ x\ y{\isachardoublequoteclose}\isadelimproof
\endisadelimproof
\isanewline}%
\SNIP{lemma:--1}{%
\isadelimproof
\ \ \endisadelimproof
\isatagproof
\isakeywordONE{by}\isamarkupfalse%
{\isacharparenleft}{\kern0pt}simp\ only{\isacharcolon}{\kern0pt}\ StrictRefEq\isactrlsub O\isactrlsub b\isactrlsub j\isactrlsub e\isactrlsub c\isactrlsub t\isactrlsub {\isacharunderscore}{\kern0pt}\isactrlsub B\isactrlsub r\isactrlsub a\isactrlsub k\isactrlsub e\isactrlsub C\isactrlsub o\isactrlsub m\isactrlsub p\isactrlsub o\isactrlsub n\isactrlsub e\isactrlsub n\isactrlsub t{\isacharparenright}{\kern0pt}\endisatagproof
\isadelimproof
\endisadelimproof
}%
\SNIP{lemma:--0}{%
\setisabellecontext{Brake{\isacharunderscore}{\kern0pt}System}%
\isakeywordONE{lemma}\isamarkupfalse%
{\isacharbrackleft}{\kern0pt}code{\isacharunderscore}{\kern0pt}unfold{\isacharbrackright}{\kern0pt}{\isacharcolon}{\kern0pt}\ {\isachardoublequoteopen}{\isacharparenleft}{\kern0pt}{\isacharparenleft}{\kern0pt}x{\isacharcolon}{\kern0pt}{\isacharcolon}{\kern0pt}ABSSensor{\isacharparenright}{\kern0pt}\ {\isasymdoteq}\ y{\isacharparenright}{\kern0pt}\ {\isacharequal}{\kern0pt}\ StrictRefEq\isactrlsub O\isactrlsub b\isactrlsub j\isactrlsub e\isactrlsub c\isactrlsub t\ x\ y{\isachardoublequoteclose}\isadelimproof
\endisadelimproof
\isanewline}%
\SNIP{lemma:--1}{%
\isadelimproof
\ \ \endisadelimproof
\isatagproof
\isakeywordONE{by}\isamarkupfalse%
{\isacharparenleft}{\kern0pt}simp\ only{\isacharcolon}{\kern0pt}\ StrictRefEq\isactrlsub O\isactrlsub b\isactrlsub j\isactrlsub e\isactrlsub c\isactrlsub t\isactrlsub {\isacharunderscore}{\kern0pt}\isactrlsub A\isactrlsub B\isactrlsub S\isactrlsub S\isactrlsub e\isactrlsub n\isactrlsub s\isactrlsub o\isactrlsub r{\isacharparenright}{\kern0pt}\endisatagproof
\isadelimproof
\endisadelimproof
}%
\SNIP{lemma:--0}{%
\setisabellecontext{Brake{\isacharunderscore}{\kern0pt}System}%
\isakeywordONE{lemma}\isamarkupfalse%
{\isacharbrackleft}{\kern0pt}code{\isacharunderscore}{\kern0pt}unfold{\isacharbrackright}{\kern0pt}{\isacharcolon}{\kern0pt}\ {\isachardoublequoteopen}{\isacharparenleft}{\kern0pt}{\isacharparenleft}{\kern0pt}x{\isacharcolon}{\kern0pt}{\isacharcolon}{\kern0pt}BrakeCaliper{\isacharparenright}{\kern0pt}\ {\isasymdoteq}\ y{\isacharparenright}{\kern0pt}\ {\isacharequal}{\kern0pt}\ StrictRefEq\isactrlsub O\isactrlsub b\isactrlsub j\isactrlsub e\isactrlsub c\isactrlsub t\ x\ y{\isachardoublequoteclose}\isadelimproof
\endisadelimproof
\isanewline}%
\SNIP{lemma:--1}{%
\isadelimproof
\ \ \endisadelimproof
\isatagproof
\isakeywordONE{by}\isamarkupfalse%
{\isacharparenleft}{\kern0pt}simp\ only{\isacharcolon}{\kern0pt}\ StrictRefEq\isactrlsub O\isactrlsub b\isactrlsub j\isactrlsub e\isactrlsub c\isactrlsub t\isactrlsub {\isacharunderscore}{\kern0pt}\isactrlsub B\isactrlsub r\isactrlsub a\isactrlsub k\isactrlsub e\isactrlsub C\isactrlsub a\isactrlsub l\isactrlsub i\isactrlsub p\isactrlsub e\isactrlsub r{\isacharparenright}{\kern0pt}\endisatagproof
\isadelimproof
\endisadelimproof
}%
\SNIP{lemma:--0}{%
\setisabellecontext{Brake{\isacharunderscore}{\kern0pt}System}%
\isakeywordONE{lemma}\isamarkupfalse%
{\isacharbrackleft}{\kern0pt}code{\isacharunderscore}{\kern0pt}unfold{\isacharbrackright}{\kern0pt}{\isacharcolon}{\kern0pt}\ {\isachardoublequoteopen}{\isacharparenleft}{\kern0pt}{\isacharparenleft}{\kern0pt}x{\isacharcolon}{\kern0pt}{\isacharcolon}{\kern0pt}BrakeHose{\isacharparenright}{\kern0pt}\ {\isasymdoteq}\ y{\isacharparenright}{\kern0pt}\ {\isacharequal}{\kern0pt}\ StrictRefEq\isactrlsub O\isactrlsub b\isactrlsub j\isactrlsub e\isactrlsub c\isactrlsub t\ x\ y{\isachardoublequoteclose}\isadelimproof
\endisadelimproof
\isanewline}%
\SNIP{lemma:--1}{%
\isadelimproof
\ \ \endisadelimproof
\isatagproof
\isakeywordONE{by}\isamarkupfalse%
{\isacharparenleft}{\kern0pt}simp\ only{\isacharcolon}{\kern0pt}\ StrictRefEq\isactrlsub O\isactrlsub b\isactrlsub j\isactrlsub e\isactrlsub c\isactrlsub t\isactrlsub {\isacharunderscore}{\kern0pt}\isactrlsub B\isactrlsub r\isactrlsub a\isactrlsub k\isactrlsub e\isactrlsub H\isactrlsub o\isactrlsub s\isactrlsub e{\isacharparenright}{\kern0pt}\endisatagproof
\isadelimproof
\endisadelimproof
}%
\SNIP{lemma:--0}{%
\setisabellecontext{Brake{\isacharunderscore}{\kern0pt}System}%
\isakeywordONE{lemma}\isamarkupfalse%
{\isacharbrackleft}{\kern0pt}code{\isacharunderscore}{\kern0pt}unfold{\isacharbrackright}{\kern0pt}{\isacharcolon}{\kern0pt}\ {\isachardoublequoteopen}{\isacharparenleft}{\kern0pt}{\isacharparenleft}{\kern0pt}x{\isacharcolon}{\kern0pt}{\isacharcolon}{\kern0pt}BrakeDisk{\isacharparenright}{\kern0pt}\ {\isasymdoteq}\ y{\isacharparenright}{\kern0pt}\ {\isacharequal}{\kern0pt}\ StrictRefEq\isactrlsub O\isactrlsub b\isactrlsub j\isactrlsub e\isactrlsub c\isactrlsub t\ x\ y{\isachardoublequoteclose}\isadelimproof
\endisadelimproof
\isanewline}%
\SNIP{lemma:--1}{%
\isadelimproof
\ \ \endisadelimproof
\isatagproof
\isakeywordONE{by}\isamarkupfalse%
{\isacharparenleft}{\kern0pt}simp\ only{\isacharcolon}{\kern0pt}\ StrictRefEq\isactrlsub O\isactrlsub b\isactrlsub j\isactrlsub e\isactrlsub c\isactrlsub t\isactrlsub {\isacharunderscore}{\kern0pt}\isactrlsub B\isactrlsub r\isactrlsub a\isactrlsub k\isactrlsub e\isactrlsub D\isactrlsub i\isactrlsub s\isactrlsub k{\isacharparenright}{\kern0pt}\endisatagproof
\isadelimproof
\endisadelimproof
}%
\SNIP{lemma:--0}{%
\setisabellecontext{Brake{\isacharunderscore}{\kern0pt}System}%
\isakeywordONE{lemma}\isamarkupfalse%
{\isacharbrackleft}{\kern0pt}code{\isacharunderscore}{\kern0pt}unfold{\isacharbrackright}{\kern0pt}{\isacharcolon}{\kern0pt}\ {\isachardoublequoteopen}{\isacharparenleft}{\kern0pt}{\isacharparenleft}{\kern0pt}x{\isacharcolon}{\kern0pt}{\isacharcolon}{\kern0pt}BrakePad{\isacharparenright}{\kern0pt}\ {\isasymdoteq}\ y{\isacharparenright}{\kern0pt}\ {\isacharequal}{\kern0pt}\ StrictRefEq\isactrlsub O\isactrlsub b\isactrlsub j\isactrlsub e\isactrlsub c\isactrlsub t\ x\ y{\isachardoublequoteclose}\isadelimproof
\endisadelimproof
\isanewline}%
\SNIP{lemma:--1}{%
\isadelimproof
\ \ \endisadelimproof
\isatagproof
\isakeywordONE{by}\isamarkupfalse%
{\isacharparenleft}{\kern0pt}simp\ only{\isacharcolon}{\kern0pt}\ StrictRefEq\isactrlsub O\isactrlsub b\isactrlsub j\isactrlsub e\isactrlsub c\isactrlsub t\isactrlsub {\isacharunderscore}{\kern0pt}\isactrlsub B\isactrlsub r\isactrlsub a\isactrlsub k\isactrlsub e\isactrlsub P\isactrlsub a\isactrlsub d{\isacharparenright}{\kern0pt}\endisatagproof
\isadelimproof
\endisadelimproof
}%
\SNIP{lemma:--0}{%
\setisabellecontext{Brake{\isacharunderscore}{\kern0pt}System}%
\isakeywordONE{lemma}\isamarkupfalse%
{\isacharbrackleft}{\kern0pt}code{\isacharunderscore}{\kern0pt}unfold{\isacharbrackright}{\kern0pt}{\isacharcolon}{\kern0pt}\ {\isachardoublequoteopen}{\isacharparenleft}{\kern0pt}{\isacharparenleft}{\kern0pt}x{\isacharcolon}{\kern0pt}{\isacharcolon}{\kern0pt}CAD{\isacharunderscore}{\kern0pt}Model{\isacharparenright}{\kern0pt}\ {\isasymdoteq}\ y{\isacharparenright}{\kern0pt}\ {\isacharequal}{\kern0pt}\ StrictRefEq\isactrlsub O\isactrlsub b\isactrlsub j\isactrlsub e\isactrlsub c\isactrlsub t\ x\ y{\isachardoublequoteclose}\isadelimproof
\endisadelimproof
\isanewline}%
\SNIP{lemma:--1}{%
\isadelimproof
\ \ \endisadelimproof
\isatagproof
\isakeywordONE{by}\isamarkupfalse%
{\isacharparenleft}{\kern0pt}simp\ only{\isacharcolon}{\kern0pt}\ StrictRefEq\isactrlsub O\isactrlsub b\isactrlsub j\isactrlsub e\isactrlsub c\isactrlsub t\isactrlsub {\isacharunderscore}{\kern0pt}\isactrlsub C\isactrlsub A\isactrlsub D\isactrlsub {\isacharunderscore}{\kern0pt}\isactrlsub M\isactrlsub o\isactrlsub d\isactrlsub e\isactrlsub l{\isacharparenright}{\kern0pt}\endisatagproof
\isadelimproof
\endisadelimproof
}%
\SNIP{lemma:--0}{%
\setisabellecontext{Brake{\isacharunderscore}{\kern0pt}System}%
\isakeywordONE{lemma}\isamarkupfalse%
{\isacharbrackleft}{\kern0pt}code{\isacharunderscore}{\kern0pt}unfold{\isacharbrackright}{\kern0pt}{\isacharcolon}{\kern0pt}\ {\isachardoublequoteopen}{\isacharparenleft}{\kern0pt}{\isacharparenleft}{\kern0pt}x{\isacharcolon}{\kern0pt}{\isacharcolon}{\kern0pt}Namespace{\isacharparenright}{\kern0pt}\ {\isasymdoteq}\ y{\isacharparenright}{\kern0pt}\ {\isacharequal}{\kern0pt}\ StrictRefEq\isactrlsub O\isactrlsub b\isactrlsub j\isactrlsub e\isactrlsub c\isactrlsub t\ x\ y{\isachardoublequoteclose}\isadelimproof
\endisadelimproof
\isanewline}%
\SNIP{lemma:--1}{%
\isadelimproof
\ \ \endisadelimproof
\isatagproof
\isakeywordONE{by}\isamarkupfalse%
{\isacharparenleft}{\kern0pt}simp\ only{\isacharcolon}{\kern0pt}\ StrictRefEq\isactrlsub O\isactrlsub b\isactrlsub j\isactrlsub e\isactrlsub c\isactrlsub t\isactrlsub {\isacharunderscore}{\kern0pt}\isactrlsub N\isactrlsub a\isactrlsub m\isactrlsub e\isactrlsub s\isactrlsub p\isactrlsub a\isactrlsub c\isactrlsub e{\isacharparenright}{\kern0pt}\endisatagproof
\isadelimproof
\endisadelimproof
}%
\SNIP{lemma:--0}{%
\setisabellecontext{Brake{\isacharunderscore}{\kern0pt}System}%
\isakeywordONE{lemma}\isamarkupfalse%
{\isacharbrackleft}{\kern0pt}code{\isacharunderscore}{\kern0pt}unfold{\isacharbrackright}{\kern0pt}{\isacharcolon}{\kern0pt}\ {\isachardoublequoteopen}{\isacharparenleft}{\kern0pt}{\isacharparenleft}{\kern0pt}x{\isacharcolon}{\kern0pt}{\isacharcolon}{\kern0pt}Parameter{\isacharparenright}{\kern0pt}\ {\isasymdoteq}\ y{\isacharparenright}{\kern0pt}\ {\isacharequal}{\kern0pt}\ StrictRefEq\isactrlsub O\isactrlsub b\isactrlsub j\isactrlsub e\isactrlsub c\isactrlsub t\ x\ y{\isachardoublequoteclose}\isadelimproof
\endisadelimproof
\isanewline}%
\SNIP{lemma:--1}{%
\isadelimproof
\ \ \endisadelimproof
\isatagproof
\isakeywordONE{by}\isamarkupfalse%
{\isacharparenleft}{\kern0pt}simp\ only{\isacharcolon}{\kern0pt}\ StrictRefEq\isactrlsub O\isactrlsub b\isactrlsub j\isactrlsub e\isactrlsub c\isactrlsub t\isactrlsub {\isacharunderscore}{\kern0pt}\isactrlsub P\isactrlsub a\isactrlsub r\isactrlsub a\isactrlsub m\isactrlsub e\isactrlsub t\isactrlsub e\isactrlsub r{\isacharparenright}{\kern0pt}\endisatagproof
\isadelimproof
\endisadelimproof
}%
\SNIP{lemma:--0}{%
\setisabellecontext{Brake{\isacharunderscore}{\kern0pt}System}%
\isakeywordONE{lemma}\isamarkupfalse%
{\isacharbrackleft}{\kern0pt}code{\isacharunderscore}{\kern0pt}unfold{\isacharbrackright}{\kern0pt}{\isacharcolon}{\kern0pt}\ {\isachardoublequoteopen}{\isacharparenleft}{\kern0pt}{\isacharparenleft}{\kern0pt}x{\isacharcolon}{\kern0pt}{\isacharcolon}{\kern0pt}NumericParameter{\isacharparenright}{\kern0pt}\ {\isasymdoteq}\ y{\isacharparenright}{\kern0pt}\ {\isacharequal}{\kern0pt}\ StrictRefEq\isactrlsub O\isactrlsub b\isactrlsub j\isactrlsub e\isactrlsub c\isactrlsub t\ x\ y{\isachardoublequoteclose}\isadelimproof
\endisadelimproof
\isanewline}%
\SNIP{lemma:--1}{%
\isadelimproof
\ \ \endisadelimproof
\isatagproof
\isakeywordONE{by}\isamarkupfalse%
{\isacharparenleft}{\kern0pt}simp\ only{\isacharcolon}{\kern0pt}\ StrictRefEq\isactrlsub O\isactrlsub b\isactrlsub j\isactrlsub e\isactrlsub c\isactrlsub t\isactrlsub {\isacharunderscore}{\kern0pt}\isactrlsub N\isactrlsub u\isactrlsub m\isactrlsub e\isactrlsub r\isactrlsub i\isactrlsub c\isactrlsub P\isactrlsub a\isactrlsub r\isactrlsub a\isactrlsub m\isactrlsub e\isactrlsub t\isactrlsub e\isactrlsub r{\isacharparenright}{\kern0pt}\endisatagproof
\isadelimproof
\endisadelimproof
}%
\SNIP{lemma:--0}{%
\setisabellecontext{Brake{\isacharunderscore}{\kern0pt}System}%
\isakeywordONE{lemma}\isamarkupfalse%
{\isacharbrackleft}{\kern0pt}code{\isacharunderscore}{\kern0pt}unfold{\isacharbrackright}{\kern0pt}{\isacharcolon}{\kern0pt}\ {\isachardoublequoteopen}{\isacharparenleft}{\kern0pt}{\isacharparenleft}{\kern0pt}x{\isacharcolon}{\kern0pt}{\isacharcolon}{\kern0pt}StringParameter{\isacharparenright}{\kern0pt}\ {\isasymdoteq}\ y{\isacharparenright}{\kern0pt}\ {\isacharequal}{\kern0pt}\ StrictRefEq\isactrlsub O\isactrlsub b\isactrlsub j\isactrlsub e\isactrlsub c\isactrlsub t\ x\ y{\isachardoublequoteclose}\isadelimproof
\endisadelimproof
\isanewline}%
\SNIP{lemma:--1}{%
\isadelimproof
\ \ \endisadelimproof
\isatagproof
\isakeywordONE{by}\isamarkupfalse%
{\isacharparenleft}{\kern0pt}simp\ only{\isacharcolon}{\kern0pt}\ StrictRefEq\isactrlsub O\isactrlsub b\isactrlsub j\isactrlsub e\isactrlsub c\isactrlsub t\isactrlsub {\isacharunderscore}{\kern0pt}\isactrlsub S\isactrlsub t\isactrlsub r\isactrlsub i\isactrlsub n\isactrlsub g\isactrlsub P\isactrlsub a\isactrlsub r\isactrlsub a\isactrlsub m\isactrlsub e\isactrlsub t\isactrlsub e\isactrlsub r{\isacharparenright}{\kern0pt}\endisatagproof
\isadelimproof
\endisadelimproof
}%
\SNIP{lemma:--0}{%
\setisabellecontext{Brake{\isacharunderscore}{\kern0pt}System}%
\isakeywordONE{lemma}\isamarkupfalse%
{\isacharbrackleft}{\kern0pt}code{\isacharunderscore}{\kern0pt}unfold{\isacharbrackright}{\kern0pt}{\isacharcolon}{\kern0pt}\ {\isachardoublequoteopen}{\isacharparenleft}{\kern0pt}{\isacharparenleft}{\kern0pt}x{\isacharcolon}{\kern0pt}{\isacharcolon}{\kern0pt}BooleanParameter{\isacharparenright}{\kern0pt}\ {\isasymdoteq}\ y{\isacharparenright}{\kern0pt}\ {\isacharequal}{\kern0pt}\ StrictRefEq\isactrlsub O\isactrlsub b\isactrlsub j\isactrlsub e\isactrlsub c\isactrlsub t\ x\ y{\isachardoublequoteclose}\isadelimproof
\endisadelimproof
\isanewline}%
\SNIP{lemma:--1}{%
\isadelimproof
\ \ \endisadelimproof
\isatagproof
\isakeywordONE{by}\isamarkupfalse%
{\isacharparenleft}{\kern0pt}simp\ only{\isacharcolon}{\kern0pt}\ StrictRefEq\isactrlsub O\isactrlsub b\isactrlsub j\isactrlsub e\isactrlsub c\isactrlsub t\isactrlsub {\isacharunderscore}{\kern0pt}\isactrlsub B\isactrlsub o\isactrlsub o\isactrlsub l\isactrlsub e\isactrlsub a\isactrlsub n\isactrlsub P\isactrlsub a\isactrlsub r\isactrlsub a\isactrlsub m\isactrlsub e\isactrlsub t\isactrlsub e\isactrlsub r{\isacharparenright}{\kern0pt}\endisatagproof
\isadelimproof
\endisadelimproof
}%
\SNIP{subsection:6ca1e0-0}{%
\setisabellecontext{Brake{\isacharunderscore}{\kern0pt}System}%
\isadelimdocument
\endisadelimdocument
\isatagdocument
OCL Usage of OclAsType\isamarkuptrue%
\endisatagdocument
\isadelimdocument
\endisadelimdocument
}%
\SNIP{consts:OclAsTypeBrakeSystem-0}{%
\setisabellecontext{Brake{\isacharunderscore}{\kern0pt}System}%
\isakeywordONE{consts}\isamarkupfalse%
\ OclAsType\isactrlsub B\isactrlsub r\isactrlsub a\isactrlsub k\isactrlsub e\isactrlsub S\isactrlsub y\isactrlsub s\isactrlsub t\isactrlsub e\isactrlsub m\ {\isacharcolon}{\kern0pt}{\isacharcolon}{\kern0pt}\ {\isachardoublequoteopen}{\isacharprime}{\kern0pt}{\isasymalpha}\ {\isasymRightarrow}\ BrakeSystem{\isachardoublequoteclose}\ {\isacharparenleft}{\kern0pt}{\isachardoublequoteopen}{\isacharparenleft}{\kern0pt}{\isacharunderscore}{\kern0pt}{\isacharparenright}{\kern0pt}\ {\isachardot}{\kern0pt}oclAsType{\isacharprime}{\kern0pt}{\isacharparenleft}{\kern0pt}BrakeSystem{\isacharprime}{\kern0pt}{\isacharparenright}{\kern0pt}{\isachardoublequoteclose}{\isacharparenright}{\kern0pt}}%
\SNIP{consts:OclAsTypeBrakeComponent-0}{%
\setisabellecontext{Brake{\isacharunderscore}{\kern0pt}System}%
\isakeywordONE{consts}\isamarkupfalse%
\ OclAsType\isactrlsub B\isactrlsub r\isactrlsub a\isactrlsub k\isactrlsub e\isactrlsub C\isactrlsub o\isactrlsub m\isactrlsub p\isactrlsub o\isactrlsub n\isactrlsub e\isactrlsub n\isactrlsub t\ {\isacharcolon}{\kern0pt}{\isacharcolon}{\kern0pt}\ {\isachardoublequoteopen}{\isacharprime}{\kern0pt}{\isasymalpha}\ {\isasymRightarrow}\ BrakeComponent{\isachardoublequoteclose}\ {\isacharparenleft}{\kern0pt}{\isachardoublequoteopen}{\isacharparenleft}{\kern0pt}{\isacharunderscore}{\kern0pt}{\isacharparenright}{\kern0pt}\ {\isachardot}{\kern0pt}oclAsType{\isacharprime}{\kern0pt}{\isacharparenleft}{\kern0pt}BrakeComponent{\isacharprime}{\kern0pt}{\isacharparenright}{\kern0pt}{\isachardoublequoteclose}{\isacharparenright}{\kern0pt}}%
\SNIP{consts:OclAsTypeABSSensor-0}{%
\setisabellecontext{Brake{\isacharunderscore}{\kern0pt}System}%
\isakeywordONE{consts}\isamarkupfalse%
\ OclAsType\isactrlsub A\isactrlsub B\isactrlsub S\isactrlsub S\isactrlsub e\isactrlsub n\isactrlsub s\isactrlsub o\isactrlsub r\ {\isacharcolon}{\kern0pt}{\isacharcolon}{\kern0pt}\ {\isachardoublequoteopen}{\isacharprime}{\kern0pt}{\isasymalpha}\ {\isasymRightarrow}\ ABSSensor{\isachardoublequoteclose}\ {\isacharparenleft}{\kern0pt}{\isachardoublequoteopen}{\isacharparenleft}{\kern0pt}{\isacharunderscore}{\kern0pt}{\isacharparenright}{\kern0pt}\ {\isachardot}{\kern0pt}oclAsType{\isacharprime}{\kern0pt}{\isacharparenleft}{\kern0pt}ABSSensor{\isacharprime}{\kern0pt}{\isacharparenright}{\kern0pt}{\isachardoublequoteclose}{\isacharparenright}{\kern0pt}}%
\SNIP{consts:OclAsTypeBrakeCaliper-0}{%
\setisabellecontext{Brake{\isacharunderscore}{\kern0pt}System}%
\isakeywordONE{consts}\isamarkupfalse%
\ OclAsType\isactrlsub B\isactrlsub r\isactrlsub a\isactrlsub k\isactrlsub e\isactrlsub C\isactrlsub a\isactrlsub l\isactrlsub i\isactrlsub p\isactrlsub e\isactrlsub r\ {\isacharcolon}{\kern0pt}{\isacharcolon}{\kern0pt}\ {\isachardoublequoteopen}{\isacharprime}{\kern0pt}{\isasymalpha}\ {\isasymRightarrow}\ BrakeCaliper{\isachardoublequoteclose}\ {\isacharparenleft}{\kern0pt}{\isachardoublequoteopen}{\isacharparenleft}{\kern0pt}{\isacharunderscore}{\kern0pt}{\isacharparenright}{\kern0pt}\ {\isachardot}{\kern0pt}oclAsType{\isacharprime}{\kern0pt}{\isacharparenleft}{\kern0pt}BrakeCaliper{\isacharprime}{\kern0pt}{\isacharparenright}{\kern0pt}{\isachardoublequoteclose}{\isacharparenright}{\kern0pt}}%
\SNIP{consts:OclAsTypeBrakeHose-0}{%
\setisabellecontext{Brake{\isacharunderscore}{\kern0pt}System}%
\isakeywordONE{consts}\isamarkupfalse%
\ OclAsType\isactrlsub B\isactrlsub r\isactrlsub a\isactrlsub k\isactrlsub e\isactrlsub H\isactrlsub o\isactrlsub s\isactrlsub e\ {\isacharcolon}{\kern0pt}{\isacharcolon}{\kern0pt}\ {\isachardoublequoteopen}{\isacharprime}{\kern0pt}{\isasymalpha}\ {\isasymRightarrow}\ BrakeHose{\isachardoublequoteclose}\ {\isacharparenleft}{\kern0pt}{\isachardoublequoteopen}{\isacharparenleft}{\kern0pt}{\isacharunderscore}{\kern0pt}{\isacharparenright}{\kern0pt}\ {\isachardot}{\kern0pt}oclAsType{\isacharprime}{\kern0pt}{\isacharparenleft}{\kern0pt}BrakeHose{\isacharprime}{\kern0pt}{\isacharparenright}{\kern0pt}{\isachardoublequoteclose}{\isacharparenright}{\kern0pt}}%
\SNIP{consts:OclAsTypeBrakeDisk-0}{%
\setisabellecontext{Brake{\isacharunderscore}{\kern0pt}System}%
\isakeywordONE{consts}\isamarkupfalse%
\ OclAsType\isactrlsub B\isactrlsub r\isactrlsub a\isactrlsub k\isactrlsub e\isactrlsub D\isactrlsub i\isactrlsub s\isactrlsub k\ {\isacharcolon}{\kern0pt}{\isacharcolon}{\kern0pt}\ {\isachardoublequoteopen}{\isacharprime}{\kern0pt}{\isasymalpha}\ {\isasymRightarrow}\ BrakeDisk{\isachardoublequoteclose}\ {\isacharparenleft}{\kern0pt}{\isachardoublequoteopen}{\isacharparenleft}{\kern0pt}{\isacharunderscore}{\kern0pt}{\isacharparenright}{\kern0pt}\ {\isachardot}{\kern0pt}oclAsType{\isacharprime}{\kern0pt}{\isacharparenleft}{\kern0pt}BrakeDisk{\isacharprime}{\kern0pt}{\isacharparenright}{\kern0pt}{\isachardoublequoteclose}{\isacharparenright}{\kern0pt}}%
\SNIP{consts:OclAsTypeBrakePad-0}{%
\setisabellecontext{Brake{\isacharunderscore}{\kern0pt}System}%
\isakeywordONE{consts}\isamarkupfalse%
\ OclAsType\isactrlsub B\isactrlsub r\isactrlsub a\isactrlsub k\isactrlsub e\isactrlsub P\isactrlsub a\isactrlsub d\ {\isacharcolon}{\kern0pt}{\isacharcolon}{\kern0pt}\ {\isachardoublequoteopen}{\isacharprime}{\kern0pt}{\isasymalpha}\ {\isasymRightarrow}\ BrakePad{\isachardoublequoteclose}\ {\isacharparenleft}{\kern0pt}{\isachardoublequoteopen}{\isacharparenleft}{\kern0pt}{\isacharunderscore}{\kern0pt}{\isacharparenright}{\kern0pt}\ {\isachardot}{\kern0pt}oclAsType{\isacharprime}{\kern0pt}{\isacharparenleft}{\kern0pt}BrakePad{\isacharprime}{\kern0pt}{\isacharparenright}{\kern0pt}{\isachardoublequoteclose}{\isacharparenright}{\kern0pt}}%
\SNIP{consts:OclAsTypeCAD-Model-0}{%
\setisabellecontext{Brake{\isacharunderscore}{\kern0pt}System}%
\isakeywordONE{consts}\isamarkupfalse%
\ OclAsType\isactrlsub C\isactrlsub A\isactrlsub D\isactrlsub {\isacharunderscore}{\kern0pt}\isactrlsub M\isactrlsub o\isactrlsub d\isactrlsub e\isactrlsub l\ {\isacharcolon}{\kern0pt}{\isacharcolon}{\kern0pt}\ {\isachardoublequoteopen}{\isacharprime}{\kern0pt}{\isasymalpha}\ {\isasymRightarrow}\ CAD{\isacharunderscore}{\kern0pt}Model{\isachardoublequoteclose}\ {\isacharparenleft}{\kern0pt}{\isachardoublequoteopen}{\isacharparenleft}{\kern0pt}{\isacharunderscore}{\kern0pt}{\isacharparenright}{\kern0pt}\ {\isachardot}{\kern0pt}oclAsType{\isacharprime}{\kern0pt}{\isacharparenleft}{\kern0pt}CAD{\isacharprime}{\kern0pt}{\isacharunderscore}{\kern0pt}Model{\isacharprime}{\kern0pt}{\isacharparenright}{\kern0pt}{\isachardoublequoteclose}{\isacharparenright}{\kern0pt}}%
\SNIP{consts:OclAsTypeNamespace-0}{%
\setisabellecontext{Brake{\isacharunderscore}{\kern0pt}System}%
\isakeywordONE{consts}\isamarkupfalse%
\ OclAsType\isactrlsub N\isactrlsub a\isactrlsub m\isactrlsub e\isactrlsub s\isactrlsub p\isactrlsub a\isactrlsub c\isactrlsub e\ {\isacharcolon}{\kern0pt}{\isacharcolon}{\kern0pt}\ {\isachardoublequoteopen}{\isacharprime}{\kern0pt}{\isasymalpha}\ {\isasymRightarrow}\ Namespace{\isachardoublequoteclose}\ {\isacharparenleft}{\kern0pt}{\isachardoublequoteopen}{\isacharparenleft}{\kern0pt}{\isacharunderscore}{\kern0pt}{\isacharparenright}{\kern0pt}\ {\isachardot}{\kern0pt}oclAsType{\isacharprime}{\kern0pt}{\isacharparenleft}{\kern0pt}Namespace{\isacharprime}{\kern0pt}{\isacharparenright}{\kern0pt}{\isachardoublequoteclose}{\isacharparenright}{\kern0pt}}%
\SNIP{consts:OclAsTypeParameter-0}{%
\setisabellecontext{Brake{\isacharunderscore}{\kern0pt}System}%
\isakeywordONE{consts}\isamarkupfalse%
\ OclAsType\isactrlsub P\isactrlsub a\isactrlsub r\isactrlsub a\isactrlsub m\isactrlsub e\isactrlsub t\isactrlsub e\isactrlsub r\ {\isacharcolon}{\kern0pt}{\isacharcolon}{\kern0pt}\ {\isachardoublequoteopen}{\isacharprime}{\kern0pt}{\isasymalpha}\ {\isasymRightarrow}\ Parameter{\isachardoublequoteclose}\ {\isacharparenleft}{\kern0pt}{\isachardoublequoteopen}{\isacharparenleft}{\kern0pt}{\isacharunderscore}{\kern0pt}{\isacharparenright}{\kern0pt}\ {\isachardot}{\kern0pt}oclAsType{\isacharprime}{\kern0pt}{\isacharparenleft}{\kern0pt}Parameter{\isacharprime}{\kern0pt}{\isacharparenright}{\kern0pt}{\isachardoublequoteclose}{\isacharparenright}{\kern0pt}}%
\SNIP{consts:OclAsTypeNumericParameter-0}{%
\setisabellecontext{Brake{\isacharunderscore}{\kern0pt}System}%
\isakeywordONE{consts}\isamarkupfalse%
\ OclAsType\isactrlsub N\isactrlsub u\isactrlsub m\isactrlsub e\isactrlsub r\isactrlsub i\isactrlsub c\isactrlsub P\isactrlsub a\isactrlsub r\isactrlsub a\isactrlsub m\isactrlsub e\isactrlsub t\isactrlsub e\isactrlsub r\ {\isacharcolon}{\kern0pt}{\isacharcolon}{\kern0pt}\ {\isachardoublequoteopen}{\isacharprime}{\kern0pt}{\isasymalpha}\ {\isasymRightarrow}\ NumericParameter{\isachardoublequoteclose}\ {\isacharparenleft}{\kern0pt}{\isachardoublequoteopen}{\isacharparenleft}{\kern0pt}{\isacharunderscore}{\kern0pt}{\isacharparenright}{\kern0pt}\ {\isachardot}{\kern0pt}oclAsType{\isacharprime}{\kern0pt}{\isacharparenleft}{\kern0pt}NumericParameter{\isacharprime}{\kern0pt}{\isacharparenright}{\kern0pt}{\isachardoublequoteclose}{\isacharparenright}{\kern0pt}}%
\SNIP{consts:OclAsTypeStringParameter-0}{%
\setisabellecontext{Brake{\isacharunderscore}{\kern0pt}System}%
\isakeywordONE{consts}\isamarkupfalse%
\ OclAsType\isactrlsub S\isactrlsub t\isactrlsub r\isactrlsub i\isactrlsub n\isactrlsub g\isactrlsub P\isactrlsub a\isactrlsub r\isactrlsub a\isactrlsub m\isactrlsub e\isactrlsub t\isactrlsub e\isactrlsub r\ {\isacharcolon}{\kern0pt}{\isacharcolon}{\kern0pt}\ {\isachardoublequoteopen}{\isacharprime}{\kern0pt}{\isasymalpha}\ {\isasymRightarrow}\ StringParameter{\isachardoublequoteclose}\ {\isacharparenleft}{\kern0pt}{\isachardoublequoteopen}{\isacharparenleft}{\kern0pt}{\isacharunderscore}{\kern0pt}{\isacharparenright}{\kern0pt}\ {\isachardot}{\kern0pt}oclAsType{\isacharprime}{\kern0pt}{\isacharparenleft}{\kern0pt}StringParameter{\isacharprime}{\kern0pt}{\isacharparenright}{\kern0pt}{\isachardoublequoteclose}{\isacharparenright}{\kern0pt}}%
\SNIP{consts:OclAsTypeBooleanParameter-0}{%
\setisabellecontext{Brake{\isacharunderscore}{\kern0pt}System}%
\isakeywordONE{consts}\isamarkupfalse%
\ OclAsType\isactrlsub B\isactrlsub o\isactrlsub o\isactrlsub l\isactrlsub e\isactrlsub a\isactrlsub n\isactrlsub P\isactrlsub a\isactrlsub r\isactrlsub a\isactrlsub m\isactrlsub e\isactrlsub t\isactrlsub e\isactrlsub r\ {\isacharcolon}{\kern0pt}{\isacharcolon}{\kern0pt}\ {\isachardoublequoteopen}{\isacharprime}{\kern0pt}{\isasymalpha}\ {\isasymRightarrow}\ BooleanParameter{\isachardoublequoteclose}\ {\isacharparenleft}{\kern0pt}{\isachardoublequoteopen}{\isacharparenleft}{\kern0pt}{\isacharunderscore}{\kern0pt}{\isacharparenright}{\kern0pt}\ {\isachardot}{\kern0pt}oclAsType{\isacharprime}{\kern0pt}{\isacharparenleft}{\kern0pt}BooleanParameter{\isacharprime}{\kern0pt}{\isacharparenright}{\kern0pt}{\isachardoublequoteclose}{\isacharparenright}{\kern0pt}}%
\SNIP{subsubsection:073666-0}{%
\setisabellecontext{Brake{\isacharunderscore}{\kern0pt}System}%
\isadelimdocument
\endisadelimdocument
\isatagdocument
Auxiliary Definitions\isamarkuptrue%
\endisatagdocument
\isadelimdocument
\endisadelimdocument
}%
\SNIP{definition:OclAsTypeBrakeSystem---0}{%
\setisabellecontext{Brake{\isacharunderscore}{\kern0pt}System}%
\isakeywordONE{definition}\isamarkupfalse%
\ OclAsType\isactrlsub B\isactrlsub r\isactrlsub a\isactrlsub k\isactrlsub e\isactrlsub S\isactrlsub y\isactrlsub s\isactrlsub t\isactrlsub e\isactrlsub m{\isacharunderscore}{\kern0pt}{\isasymAA}\ {\isacharcolon}{\kern0pt}{\isacharcolon}{\kern0pt}\ {\isachardoublequoteopen}{\isasymAA}\ {\isasymRightarrow}\ {\isasymlangle}{\isasymT}\isactrlsub B\isactrlsub r\isactrlsub a\isactrlsub k\isactrlsub e\isactrlsub S\isactrlsub y\isactrlsub s\isactrlsub t\isactrlsub e\isactrlsub m{\isasymrangle}\isactrlsub {\isasymbottom}{\isachardoublequoteclose}\ \isakeywordTWO{where}\isanewline}%
\SNIP{definition:OclAsTypeBrakeSystem---1}{%
\ \ {\isachardoublequoteopen}OclAsType\isactrlsub B\isactrlsub r\isactrlsub a\isactrlsub k\isactrlsub e\isactrlsub S\isactrlsub y\isactrlsub s\isactrlsub t\isactrlsub e\isactrlsub m{\isacharunderscore}{\kern0pt}{\isasymAA}\ {\isasymequiv}\isanewline}%
\SNIP{definition:OclAsTypeBrakeSystem---2}{%
\ \ \ \ {\isacharparenleft}{\kern0pt}{\isasymlambda}\ u{\isacharcolon}{\kern0pt}{\isacharcolon}{\kern0pt}{\isasymAA}{\isachardot}{\kern0pt}\ {\isasymlfloor}case\ u\ of\ in\isactrlsub B\isactrlsub r\isactrlsub a\isactrlsub k\isactrlsub e\isactrlsub S\isactrlsub y\isactrlsub s\isactrlsub t\isactrlsub e\isactrlsub m\ {\isacharparenleft}{\kern0pt}v{\isacharcolon}{\kern0pt}{\isacharcolon}{\kern0pt}{\isasymT}\isactrlsub B\isactrlsub r\isactrlsub a\isactrlsub k\isactrlsub e\isactrlsub S\isactrlsub y\isactrlsub s\isactrlsub t\isactrlsub e\isactrlsub m{\isacharparenright}{\kern0pt}\ {\isasymRightarrow}\ v{\isasymrfloor}{\isacharparenright}{\kern0pt}{\isachardoublequoteclose}}%
\SNIP{definition:OclAsTypeBrakeComponent---0}{%
\setisabellecontext{Brake{\isacharunderscore}{\kern0pt}System}%
\isakeywordONE{definition}\isamarkupfalse%
\ OclAsType\isactrlsub B\isactrlsub r\isactrlsub a\isactrlsub k\isactrlsub e\isactrlsub C\isactrlsub o\isactrlsub m\isactrlsub p\isactrlsub o\isactrlsub n\isactrlsub e\isactrlsub n\isactrlsub t{\isacharunderscore}{\kern0pt}{\isasymAA}\ {\isacharcolon}{\kern0pt}{\isacharcolon}{\kern0pt}\ {\isachardoublequoteopen}{\isasymAA}\ {\isasymRightarrow}\ {\isasymlangle}{\isasymT}\isactrlsub B\isactrlsub r\isactrlsub a\isactrlsub k\isactrlsub e\isactrlsub C\isactrlsub o\isactrlsub m\isactrlsub p\isactrlsub o\isactrlsub n\isactrlsub e\isactrlsub n\isactrlsub t{\isasymrangle}\isactrlsub {\isasymbottom}{\isachardoublequoteclose}\ \isakeywordTWO{where}\isanewline}%
\SNIP{definition:OclAsTypeBrakeComponent---1}{%
\ \ {\isachardoublequoteopen}OclAsType\isactrlsub B\isactrlsub r\isactrlsub a\isactrlsub k\isactrlsub e\isactrlsub C\isactrlsub o\isactrlsub m\isactrlsub p\isactrlsub o\isactrlsub n\isactrlsub e\isactrlsub n\isactrlsub t{\isacharunderscore}{\kern0pt}{\isasymAA}\ {\isasymequiv}\isanewline}%
\SNIP{definition:OclAsTypeBrakeComponent---2}{%
\ \ \ \ {\isacharparenleft}{\kern0pt}{\isasymlambda}\ u{\isacharcolon}{\kern0pt}{\isacharcolon}{\kern0pt}{\isasymAA}{\isachardot}{\kern0pt}\ {\isasymlfloor}case\ u\ of\ in\isactrlsub B\isactrlsub r\isactrlsub a\isactrlsub k\isactrlsub e\isactrlsub C\isactrlsub o\isactrlsub m\isactrlsub p\isactrlsub o\isactrlsub n\isactrlsub e\isactrlsub n\isactrlsub t\ {\isacharparenleft}{\kern0pt}v{\isacharcolon}{\kern0pt}{\isacharcolon}{\kern0pt}{\isasymT}\isactrlsub B\isactrlsub r\isactrlsub a\isactrlsub k\isactrlsub e\isactrlsub C\isactrlsub o\isactrlsub m\isactrlsub p\isactrlsub o\isactrlsub n\isactrlsub e\isactrlsub n\isactrlsub t{\isacharparenright}{\kern0pt}\ {\isasymRightarrow}\ v\ {\isacharbar}{\kern0pt}\isanewline}%
\SNIP{definition:OclAsTypeBrakeComponent---3}{%
\ \ \ \ \ \ \ \ \ \ \ \ \ \ \ \ \ \ \ \ \ \ \ in\isactrlsub A\isactrlsub B\isactrlsub S\isactrlsub S\isactrlsub e\isactrlsub n\isactrlsub s\isactrlsub o\isactrlsub r\ {\isacharparenleft}{\kern0pt}mk\isactrlsub A\isactrlsub B\isactrlsub S\isactrlsub S\isactrlsub e\isactrlsub n\isactrlsub s\isactrlsub o\isactrlsub r\ oid\ a\ b\ c\ d\ {\isacharunderscore}{\kern0pt}\ {\isacharunderscore}{\kern0pt}\ {\isacharunderscore}{\kern0pt}\ {\isacharunderscore}{\kern0pt}{\isacharparenright}{\kern0pt}\ {\isasymRightarrow}\isanewline}%
\SNIP{definition:OclAsTypeBrakeComponent---4}{%
\ \ \ \ \ \ \ \ \ \ \ \ \ \ \ \ \ \ \ \ \ \ \ \ \ \ mk\isactrlsub B\isactrlsub r\isactrlsub a\isactrlsub k\isactrlsub e\isactrlsub C\isactrlsub o\isactrlsub m\isactrlsub p\isactrlsub o\isactrlsub n\isactrlsub e\isactrlsub n\isactrlsub t\ oid\ a\ b\ c\ d\ {\isacharbar}{\kern0pt}\isanewline}%
\SNIP{definition:OclAsTypeBrakeComponent---5}{%
\ \ \ \ \ \ \ \ \ \ \ \ \ \ \ \ \ \ \ \ \ \ \ in\isactrlsub B\isactrlsub r\isactrlsub a\isactrlsub k\isactrlsub e\isactrlsub C\isactrlsub a\isactrlsub l\isactrlsub i\isactrlsub p\isactrlsub e\isactrlsub r\ {\isacharparenleft}{\kern0pt}mk\isactrlsub B\isactrlsub r\isactrlsub a\isactrlsub k\isactrlsub e\isactrlsub C\isactrlsub a\isactrlsub l\isactrlsub i\isactrlsub p\isactrlsub e\isactrlsub r\ oid\ a\ b\ c\ d\ {\isacharunderscore}{\kern0pt}\ {\isacharunderscore}{\kern0pt}{\isacharparenright}{\kern0pt}\ {\isasymRightarrow}\isanewline}%
\SNIP{definition:OclAsTypeBrakeComponent---6}{%
\ \ \ \ \ \ \ \ \ \ \ \ \ \ \ \ \ \ \ \ \ \ \ \ \ \ mk\isactrlsub B\isactrlsub r\isactrlsub a\isactrlsub k\isactrlsub e\isactrlsub C\isactrlsub o\isactrlsub m\isactrlsub p\isactrlsub o\isactrlsub n\isactrlsub e\isactrlsub n\isactrlsub t\ oid\ a\ b\ c\ d\ {\isacharbar}{\kern0pt}\isanewline}%
\SNIP{definition:OclAsTypeBrakeComponent---7}{%
\ \ \ \ \ \ \ \ \ \ \ \ \ \ \ \ \ \ \ \ \ \ \ in\isactrlsub B\isactrlsub r\isactrlsub a\isactrlsub k\isactrlsub e\isactrlsub H\isactrlsub o\isactrlsub s\isactrlsub e\ {\isacharparenleft}{\kern0pt}mk\isactrlsub B\isactrlsub r\isactrlsub a\isactrlsub k\isactrlsub e\isactrlsub H\isactrlsub o\isactrlsub s\isactrlsub e\ oid\ a\ b\ c\ d\ {\isacharunderscore}{\kern0pt}\ {\isacharunderscore}{\kern0pt}\ {\isacharunderscore}{\kern0pt}{\isacharparenright}{\kern0pt}\ {\isasymRightarrow}\isanewline}%
\SNIP{definition:OclAsTypeBrakeComponent---8}{%
\ \ \ \ \ \ \ \ \ \ \ \ \ \ \ \ \ \ \ \ \ \ \ \ \ \ mk\isactrlsub B\isactrlsub r\isactrlsub a\isactrlsub k\isactrlsub e\isactrlsub C\isactrlsub o\isactrlsub m\isactrlsub p\isactrlsub o\isactrlsub n\isactrlsub e\isactrlsub n\isactrlsub t\ oid\ a\ b\ c\ d\ {\isacharbar}{\kern0pt}\isanewline}%
\SNIP{definition:OclAsTypeBrakeComponent---9}{%
\ \ \ \ \ \ \ \ \ \ \ \ \ \ \ \ \ \ \ \ \ \ \ in\isactrlsub B\isactrlsub r\isactrlsub a\isactrlsub k\isactrlsub e\isactrlsub D\isactrlsub i\isactrlsub s\isactrlsub k\ {\isacharparenleft}{\kern0pt}mk\isactrlsub B\isactrlsub r\isactrlsub a\isactrlsub k\isactrlsub e\isactrlsub D\isactrlsub i\isactrlsub s\isactrlsub k\ oid\ a\ b\ c\ d\ {\isacharunderscore}{\kern0pt}\ {\isacharunderscore}{\kern0pt}\ {\isacharunderscore}{\kern0pt}\ {\isacharunderscore}{\kern0pt}\ {\isacharunderscore}{\kern0pt}\ {\isacharunderscore}{\kern0pt}\ {\isacharunderscore}{\kern0pt}\ {\isacharunderscore}{\kern0pt}{\isacharparenright}{\kern0pt}\ {\isasymRightarrow}\isanewline}%
\SNIP{definition:OclAsTypeBrakeComponent---10}{%
\ \ \ \ \ \ \ \ \ \ \ \ \ \ \ \ \ \ \ \ \ \ \ \ \ \ mk\isactrlsub B\isactrlsub r\isactrlsub a\isactrlsub k\isactrlsub e\isactrlsub C\isactrlsub o\isactrlsub m\isactrlsub p\isactrlsub o\isactrlsub n\isactrlsub e\isactrlsub n\isactrlsub t\ oid\ a\ b\ c\ d\ {\isacharbar}{\kern0pt}\isanewline}%
\SNIP{definition:OclAsTypeBrakeComponent---11}{%
\ \ \ \ \ \ \ \ \ \ \ \ \ \ \ \ \ \ \ \ \ \ \ in\isactrlsub B\isactrlsub r\isactrlsub a\isactrlsub k\isactrlsub e\isactrlsub P\isactrlsub a\isactrlsub d\ {\isacharparenleft}{\kern0pt}mk\isactrlsub B\isactrlsub r\isactrlsub a\isactrlsub k\isactrlsub e\isactrlsub P\isactrlsub a\isactrlsub d\ oid\ a\ b\ c\ d\ {\isacharunderscore}{\kern0pt}\ {\isacharunderscore}{\kern0pt}\ {\isacharunderscore}{\kern0pt}\ {\isacharunderscore}{\kern0pt}{\isacharparenright}{\kern0pt}\ {\isasymRightarrow}\isanewline}%
\SNIP{definition:OclAsTypeBrakeComponent---12}{%
\ \ \ \ \ \ \ \ \ \ \ \ \ \ \ \ \ \ \ \ \ \ \ \ \ \ mk\isactrlsub B\isactrlsub r\isactrlsub a\isactrlsub k\isactrlsub e\isactrlsub C\isactrlsub o\isactrlsub m\isactrlsub p\isactrlsub o\isactrlsub n\isactrlsub e\isactrlsub n\isactrlsub t\ oid\ a\ b\ c\ d{\isasymrfloor}{\isacharparenright}{\kern0pt}{\isachardoublequoteclose}}%
\SNIP{definition:OclAsTypeABSSensor---0}{%
\setisabellecontext{Brake{\isacharunderscore}{\kern0pt}System}%
\isakeywordONE{definition}\isamarkupfalse%
\ OclAsType\isactrlsub A\isactrlsub B\isactrlsub S\isactrlsub S\isactrlsub e\isactrlsub n\isactrlsub s\isactrlsub o\isactrlsub r{\isacharunderscore}{\kern0pt}{\isasymAA}\ {\isacharcolon}{\kern0pt}{\isacharcolon}{\kern0pt}\ {\isachardoublequoteopen}{\isasymAA}\ {\isasymRightarrow}\ {\isasymlangle}{\isasymT}\isactrlsub A\isactrlsub B\isactrlsub S\isactrlsub S\isactrlsub e\isactrlsub n\isactrlsub s\isactrlsub o\isactrlsub r{\isasymrangle}\isactrlsub {\isasymbottom}{\isachardoublequoteclose}\ \isakeywordTWO{where}\isanewline}%
\SNIP{definition:OclAsTypeABSSensor---1}{%
\ \ {\isachardoublequoteopen}OclAsType\isactrlsub A\isactrlsub B\isactrlsub S\isactrlsub S\isactrlsub e\isactrlsub n\isactrlsub s\isactrlsub o\isactrlsub r{\isacharunderscore}{\kern0pt}{\isasymAA}\ {\isasymequiv}\isanewline}%
\SNIP{definition:OclAsTypeABSSensor---2}{%
\ \ \ \ {\isacharparenleft}{\kern0pt}{\isasymlambda}\ u{\isacharcolon}{\kern0pt}{\isacharcolon}{\kern0pt}{\isasymAA}{\isachardot}{\kern0pt}\ {\isasymlfloor}case\ u\ of\ in\isactrlsub A\isactrlsub B\isactrlsub S\isactrlsub S\isactrlsub e\isactrlsub n\isactrlsub s\isactrlsub o\isactrlsub r\ {\isacharparenleft}{\kern0pt}v{\isacharcolon}{\kern0pt}{\isacharcolon}{\kern0pt}{\isasymT}\isactrlsub A\isactrlsub B\isactrlsub S\isactrlsub S\isactrlsub e\isactrlsub n\isactrlsub s\isactrlsub o\isactrlsub r{\isacharparenright}{\kern0pt}\ {\isasymRightarrow}\ v{\isasymrfloor}{\isacharparenright}{\kern0pt}{\isachardoublequoteclose}}%
\SNIP{definition:OclAsTypeBrakeCaliper---0}{%
\setisabellecontext{Brake{\isacharunderscore}{\kern0pt}System}%
\isakeywordONE{definition}\isamarkupfalse%
\ OclAsType\isactrlsub B\isactrlsub r\isactrlsub a\isactrlsub k\isactrlsub e\isactrlsub C\isactrlsub a\isactrlsub l\isactrlsub i\isactrlsub p\isactrlsub e\isactrlsub r{\isacharunderscore}{\kern0pt}{\isasymAA}\ {\isacharcolon}{\kern0pt}{\isacharcolon}{\kern0pt}\ {\isachardoublequoteopen}{\isasymAA}\ {\isasymRightarrow}\ {\isasymlangle}{\isasymT}\isactrlsub B\isactrlsub r\isactrlsub a\isactrlsub k\isactrlsub e\isactrlsub C\isactrlsub a\isactrlsub l\isactrlsub i\isactrlsub p\isactrlsub e\isactrlsub r{\isasymrangle}\isactrlsub {\isasymbottom}{\isachardoublequoteclose}\ \isakeywordTWO{where}\isanewline}%
\SNIP{definition:OclAsTypeBrakeCaliper---1}{%
\ \ {\isachardoublequoteopen}OclAsType\isactrlsub B\isactrlsub r\isactrlsub a\isactrlsub k\isactrlsub e\isactrlsub C\isactrlsub a\isactrlsub l\isactrlsub i\isactrlsub p\isactrlsub e\isactrlsub r{\isacharunderscore}{\kern0pt}{\isasymAA}\ {\isasymequiv}\isanewline}%
\SNIP{definition:OclAsTypeBrakeCaliper---2}{%
\ \ \ \ {\isacharparenleft}{\kern0pt}{\isasymlambda}\ u{\isacharcolon}{\kern0pt}{\isacharcolon}{\kern0pt}{\isasymAA}{\isachardot}{\kern0pt}\ {\isasymlfloor}case\ u\ of\ in\isactrlsub B\isactrlsub r\isactrlsub a\isactrlsub k\isactrlsub e\isactrlsub C\isactrlsub a\isactrlsub l\isactrlsub i\isactrlsub p\isactrlsub e\isactrlsub r\ {\isacharparenleft}{\kern0pt}v{\isacharcolon}{\kern0pt}{\isacharcolon}{\kern0pt}{\isasymT}\isactrlsub B\isactrlsub r\isactrlsub a\isactrlsub k\isactrlsub e\isactrlsub C\isactrlsub a\isactrlsub l\isactrlsub i\isactrlsub p\isactrlsub e\isactrlsub r{\isacharparenright}{\kern0pt}\ {\isasymRightarrow}\ v{\isasymrfloor}{\isacharparenright}{\kern0pt}{\isachardoublequoteclose}}%
\SNIP{definition:OclAsTypeBrakeHose---0}{%
\setisabellecontext{Brake{\isacharunderscore}{\kern0pt}System}%
\isakeywordONE{definition}\isamarkupfalse%
\ OclAsType\isactrlsub B\isactrlsub r\isactrlsub a\isactrlsub k\isactrlsub e\isactrlsub H\isactrlsub o\isactrlsub s\isactrlsub e{\isacharunderscore}{\kern0pt}{\isasymAA}\ {\isacharcolon}{\kern0pt}{\isacharcolon}{\kern0pt}\ {\isachardoublequoteopen}{\isasymAA}\ {\isasymRightarrow}\ {\isasymlangle}{\isasymT}\isactrlsub B\isactrlsub r\isactrlsub a\isactrlsub k\isactrlsub e\isactrlsub H\isactrlsub o\isactrlsub s\isactrlsub e{\isasymrangle}\isactrlsub {\isasymbottom}{\isachardoublequoteclose}\ \isakeywordTWO{where}\isanewline}%
\SNIP{definition:OclAsTypeBrakeHose---1}{%
\ \ {\isachardoublequoteopen}OclAsType\isactrlsub B\isactrlsub r\isactrlsub a\isactrlsub k\isactrlsub e\isactrlsub H\isactrlsub o\isactrlsub s\isactrlsub e{\isacharunderscore}{\kern0pt}{\isasymAA}\ {\isasymequiv}\isanewline}%
\SNIP{definition:OclAsTypeBrakeHose---2}{%
\ \ \ \ {\isacharparenleft}{\kern0pt}{\isasymlambda}\ u{\isacharcolon}{\kern0pt}{\isacharcolon}{\kern0pt}{\isasymAA}{\isachardot}{\kern0pt}\ {\isasymlfloor}case\ u\ of\ in\isactrlsub B\isactrlsub r\isactrlsub a\isactrlsub k\isactrlsub e\isactrlsub H\isactrlsub o\isactrlsub s\isactrlsub e\ {\isacharparenleft}{\kern0pt}v{\isacharcolon}{\kern0pt}{\isacharcolon}{\kern0pt}{\isasymT}\isactrlsub B\isactrlsub r\isactrlsub a\isactrlsub k\isactrlsub e\isactrlsub H\isactrlsub o\isactrlsub s\isactrlsub e{\isacharparenright}{\kern0pt}\ {\isasymRightarrow}\ v{\isasymrfloor}{\isacharparenright}{\kern0pt}{\isachardoublequoteclose}}%
\SNIP{definition:OclAsTypeBrakeDisk---0}{%
\setisabellecontext{Brake{\isacharunderscore}{\kern0pt}System}%
\isakeywordONE{definition}\isamarkupfalse%
\ OclAsType\isactrlsub B\isactrlsub r\isactrlsub a\isactrlsub k\isactrlsub e\isactrlsub D\isactrlsub i\isactrlsub s\isactrlsub k{\isacharunderscore}{\kern0pt}{\isasymAA}\ {\isacharcolon}{\kern0pt}{\isacharcolon}{\kern0pt}\ {\isachardoublequoteopen}{\isasymAA}\ {\isasymRightarrow}\ {\isasymlangle}{\isasymT}\isactrlsub B\isactrlsub r\isactrlsub a\isactrlsub k\isactrlsub e\isactrlsub D\isactrlsub i\isactrlsub s\isactrlsub k{\isasymrangle}\isactrlsub {\isasymbottom}{\isachardoublequoteclose}\ \isakeywordTWO{where}\isanewline}%
\SNIP{definition:OclAsTypeBrakeDisk---1}{%
\ \ {\isachardoublequoteopen}OclAsType\isactrlsub B\isactrlsub r\isactrlsub a\isactrlsub k\isactrlsub e\isactrlsub D\isactrlsub i\isactrlsub s\isactrlsub k{\isacharunderscore}{\kern0pt}{\isasymAA}\ {\isasymequiv}\isanewline}%
\SNIP{definition:OclAsTypeBrakeDisk---2}{%
\ \ \ \ {\isacharparenleft}{\kern0pt}{\isasymlambda}\ u{\isacharcolon}{\kern0pt}{\isacharcolon}{\kern0pt}{\isasymAA}{\isachardot}{\kern0pt}\ {\isasymlfloor}case\ u\ of\ in\isactrlsub B\isactrlsub r\isactrlsub a\isactrlsub k\isactrlsub e\isactrlsub D\isactrlsub i\isactrlsub s\isactrlsub k\ {\isacharparenleft}{\kern0pt}v{\isacharcolon}{\kern0pt}{\isacharcolon}{\kern0pt}{\isasymT}\isactrlsub B\isactrlsub r\isactrlsub a\isactrlsub k\isactrlsub e\isactrlsub D\isactrlsub i\isactrlsub s\isactrlsub k{\isacharparenright}{\kern0pt}\ {\isasymRightarrow}\ v{\isasymrfloor}{\isacharparenright}{\kern0pt}{\isachardoublequoteclose}}%
\SNIP{definition:OclAsTypeBrakePad---0}{%
\setisabellecontext{Brake{\isacharunderscore}{\kern0pt}System}%
\isakeywordONE{definition}\isamarkupfalse%
\ OclAsType\isactrlsub B\isactrlsub r\isactrlsub a\isactrlsub k\isactrlsub e\isactrlsub P\isactrlsub a\isactrlsub d{\isacharunderscore}{\kern0pt}{\isasymAA}\ {\isacharcolon}{\kern0pt}{\isacharcolon}{\kern0pt}\ {\isachardoublequoteopen}{\isasymAA}\ {\isasymRightarrow}\ {\isasymlangle}{\isasymT}\isactrlsub B\isactrlsub r\isactrlsub a\isactrlsub k\isactrlsub e\isactrlsub P\isactrlsub a\isactrlsub d{\isasymrangle}\isactrlsub {\isasymbottom}{\isachardoublequoteclose}\ \isakeywordTWO{where}\isanewline}%
\SNIP{definition:OclAsTypeBrakePad---1}{%
\ \ {\isachardoublequoteopen}OclAsType\isactrlsub B\isactrlsub r\isactrlsub a\isactrlsub k\isactrlsub e\isactrlsub P\isactrlsub a\isactrlsub d{\isacharunderscore}{\kern0pt}{\isasymAA}\ {\isasymequiv}\isanewline}%
\SNIP{definition:OclAsTypeBrakePad---2}{%
\ \ \ \ {\isacharparenleft}{\kern0pt}{\isasymlambda}\ u{\isacharcolon}{\kern0pt}{\isacharcolon}{\kern0pt}{\isasymAA}{\isachardot}{\kern0pt}\ {\isasymlfloor}case\ u\ of\ in\isactrlsub B\isactrlsub r\isactrlsub a\isactrlsub k\isactrlsub e\isactrlsub P\isactrlsub a\isactrlsub d\ {\isacharparenleft}{\kern0pt}v{\isacharcolon}{\kern0pt}{\isacharcolon}{\kern0pt}{\isasymT}\isactrlsub B\isactrlsub r\isactrlsub a\isactrlsub k\isactrlsub e\isactrlsub P\isactrlsub a\isactrlsub d{\isacharparenright}{\kern0pt}\ {\isasymRightarrow}\ v{\isasymrfloor}{\isacharparenright}{\kern0pt}{\isachardoublequoteclose}}%
\SNIP{definition:OclAsTypeCAD-Model---0}{%
\setisabellecontext{Brake{\isacharunderscore}{\kern0pt}System}%
\isakeywordONE{definition}\isamarkupfalse%
\ OclAsType\isactrlsub C\isactrlsub A\isactrlsub D\isactrlsub {\isacharunderscore}{\kern0pt}\isactrlsub M\isactrlsub o\isactrlsub d\isactrlsub e\isactrlsub l{\isacharunderscore}{\kern0pt}{\isasymAA}\ {\isacharcolon}{\kern0pt}{\isacharcolon}{\kern0pt}\ {\isachardoublequoteopen}{\isasymAA}\ {\isasymRightarrow}\ {\isasymlangle}{\isasymT}\isactrlsub C\isactrlsub A\isactrlsub D\isactrlsub {\isacharunderscore}{\kern0pt}\isactrlsub M\isactrlsub o\isactrlsub d\isactrlsub e\isactrlsub l{\isasymrangle}\isactrlsub {\isasymbottom}{\isachardoublequoteclose}\ \isakeywordTWO{where}\isanewline}%
\SNIP{definition:OclAsTypeCAD-Model---1}{%
\ \ {\isachardoublequoteopen}OclAsType\isactrlsub C\isactrlsub A\isactrlsub D\isactrlsub {\isacharunderscore}{\kern0pt}\isactrlsub M\isactrlsub o\isactrlsub d\isactrlsub e\isactrlsub l{\isacharunderscore}{\kern0pt}{\isasymAA}\ {\isasymequiv}\isanewline}%
\SNIP{definition:OclAsTypeCAD-Model---2}{%
\ \ \ \ {\isacharparenleft}{\kern0pt}{\isasymlambda}\ u{\isacharcolon}{\kern0pt}{\isacharcolon}{\kern0pt}{\isasymAA}{\isachardot}{\kern0pt}\ {\isasymlfloor}case\ u\ of\ in\isactrlsub C\isactrlsub A\isactrlsub D\isactrlsub {\isacharunderscore}{\kern0pt}\isactrlsub M\isactrlsub o\isactrlsub d\isactrlsub e\isactrlsub l\ {\isacharparenleft}{\kern0pt}v{\isacharcolon}{\kern0pt}{\isacharcolon}{\kern0pt}{\isasymT}\isactrlsub C\isactrlsub A\isactrlsub D\isactrlsub {\isacharunderscore}{\kern0pt}\isactrlsub M\isactrlsub o\isactrlsub d\isactrlsub e\isactrlsub l{\isacharparenright}{\kern0pt}\ {\isasymRightarrow}\ v{\isasymrfloor}{\isacharparenright}{\kern0pt}{\isachardoublequoteclose}}%
\SNIP{definition:OclAsTypeNamespace---0}{%
\setisabellecontext{Brake{\isacharunderscore}{\kern0pt}System}%
\isakeywordONE{definition}\isamarkupfalse%
\ OclAsType\isactrlsub N\isactrlsub a\isactrlsub m\isactrlsub e\isactrlsub s\isactrlsub p\isactrlsub a\isactrlsub c\isactrlsub e{\isacharunderscore}{\kern0pt}{\isasymAA}\ {\isacharcolon}{\kern0pt}{\isacharcolon}{\kern0pt}\ {\isachardoublequoteopen}{\isasymAA}\ {\isasymRightarrow}\ {\isasymlangle}{\isasymT}\isactrlsub N\isactrlsub a\isactrlsub m\isactrlsub e\isactrlsub s\isactrlsub p\isactrlsub a\isactrlsub c\isactrlsub e{\isasymrangle}\isactrlsub {\isasymbottom}{\isachardoublequoteclose}\ \isakeywordTWO{where}\isanewline}%
\SNIP{definition:OclAsTypeNamespace---1}{%
\ \ {\isachardoublequoteopen}OclAsType\isactrlsub N\isactrlsub a\isactrlsub m\isactrlsub e\isactrlsub s\isactrlsub p\isactrlsub a\isactrlsub c\isactrlsub e{\isacharunderscore}{\kern0pt}{\isasymAA}\ {\isasymequiv}\isanewline}%
\SNIP{definition:OclAsTypeNamespace---2}{%
\ \ \ \ {\isacharparenleft}{\kern0pt}{\isasymlambda}\ u{\isacharcolon}{\kern0pt}{\isacharcolon}{\kern0pt}{\isasymAA}{\isachardot}{\kern0pt}\ {\isasymlfloor}case\ u\ of\ in\isactrlsub N\isactrlsub a\isactrlsub m\isactrlsub e\isactrlsub s\isactrlsub p\isactrlsub a\isactrlsub c\isactrlsub e\ {\isacharparenleft}{\kern0pt}v{\isacharcolon}{\kern0pt}{\isacharcolon}{\kern0pt}{\isasymT}\isactrlsub N\isactrlsub a\isactrlsub m\isactrlsub e\isactrlsub s\isactrlsub p\isactrlsub a\isactrlsub c\isactrlsub e{\isacharparenright}{\kern0pt}\ {\isasymRightarrow}\ v{\isasymrfloor}{\isacharparenright}{\kern0pt}{\isachardoublequoteclose}}%
\SNIP{definition:OclAsTypeParameter---0}{%
\setisabellecontext{Brake{\isacharunderscore}{\kern0pt}System}%
\isakeywordONE{definition}\isamarkupfalse%
\ OclAsType\isactrlsub P\isactrlsub a\isactrlsub r\isactrlsub a\isactrlsub m\isactrlsub e\isactrlsub t\isactrlsub e\isactrlsub r{\isacharunderscore}{\kern0pt}{\isasymAA}\ {\isacharcolon}{\kern0pt}{\isacharcolon}{\kern0pt}\ {\isachardoublequoteopen}{\isasymAA}\ {\isasymRightarrow}\ {\isasymlangle}{\isasymT}\isactrlsub P\isactrlsub a\isactrlsub r\isactrlsub a\isactrlsub m\isactrlsub e\isactrlsub t\isactrlsub e\isactrlsub r{\isasymrangle}\isactrlsub {\isasymbottom}{\isachardoublequoteclose}\ \isakeywordTWO{where}\isanewline}%
\SNIP{definition:OclAsTypeParameter---1}{%
\ \ {\isachardoublequoteopen}OclAsType\isactrlsub P\isactrlsub a\isactrlsub r\isactrlsub a\isactrlsub m\isactrlsub e\isactrlsub t\isactrlsub e\isactrlsub r{\isacharunderscore}{\kern0pt}{\isasymAA}\ {\isasymequiv}\isanewline}%
\SNIP{definition:OclAsTypeParameter---2}{%
\ \ \ \ {\isacharparenleft}{\kern0pt}{\isasymlambda}\ u{\isacharcolon}{\kern0pt}{\isacharcolon}{\kern0pt}{\isasymAA}{\isachardot}{\kern0pt}\ {\isasymlfloor}case\ u\ of\ in\isactrlsub P\isactrlsub a\isactrlsub r\isactrlsub a\isactrlsub m\isactrlsub e\isactrlsub t\isactrlsub e\isactrlsub r\ {\isacharparenleft}{\kern0pt}v{\isacharcolon}{\kern0pt}{\isacharcolon}{\kern0pt}{\isasymT}\isactrlsub P\isactrlsub a\isactrlsub r\isactrlsub a\isactrlsub m\isactrlsub e\isactrlsub t\isactrlsub e\isactrlsub r{\isacharparenright}{\kern0pt}\ {\isasymRightarrow}\ v\ {\isacharbar}{\kern0pt}\isanewline}%
\SNIP{definition:OclAsTypeParameter---3}{%
\ \ \ \ \ \ \ \ \ \ \ \ \ \ \ \ \ \ \ \ \ \ \ in\isactrlsub N\isactrlsub u\isactrlsub m\isactrlsub e\isactrlsub r\isactrlsub i\isactrlsub c\isactrlsub P\isactrlsub a\isactrlsub r\isactrlsub a\isactrlsub m\isactrlsub e\isactrlsub t\isactrlsub e\isactrlsub r\ {\isacharparenleft}{\kern0pt}mk\isactrlsub N\isactrlsub u\isactrlsub m\isactrlsub e\isactrlsub r\isactrlsub i\isactrlsub c\isactrlsub P\isactrlsub a\isactrlsub r\isactrlsub a\isactrlsub m\isactrlsub e\isactrlsub t\isactrlsub e\isactrlsub r\ oid\ a\ b\ c\ {\isacharunderscore}{\kern0pt}\ {\isacharunderscore}{\kern0pt}{\isacharparenright}{\kern0pt}\ {\isasymRightarrow}\isanewline}%
\SNIP{definition:OclAsTypeParameter---4}{%
\ \ \ \ \ \ \ \ \ \ \ \ \ \ \ \ \ \ \ \ \ \ \ \ \ \ mk\isactrlsub P\isactrlsub a\isactrlsub r\isactrlsub a\isactrlsub m\isactrlsub e\isactrlsub t\isactrlsub e\isactrlsub r\ oid\ a\ b\ c\ {\isacharbar}{\kern0pt}\isanewline}%
\SNIP{definition:OclAsTypeParameter---5}{%
\ \ \ \ \ \ \ \ \ \ \ \ \ \ \ \ \ \ \ \ \ \ \ in\isactrlsub S\isactrlsub t\isactrlsub r\isactrlsub i\isactrlsub n\isactrlsub g\isactrlsub P\isactrlsub a\isactrlsub r\isactrlsub a\isactrlsub m\isactrlsub e\isactrlsub t\isactrlsub e\isactrlsub r\ {\isacharparenleft}{\kern0pt}mk\isactrlsub S\isactrlsub t\isactrlsub r\isactrlsub i\isactrlsub n\isactrlsub g\isactrlsub P\isactrlsub a\isactrlsub r\isactrlsub a\isactrlsub m\isactrlsub e\isactrlsub t\isactrlsub e\isactrlsub r\ oid\ a\ b\ c\ {\isacharunderscore}{\kern0pt}\ {\isacharunderscore}{\kern0pt}{\isacharparenright}{\kern0pt}\ {\isasymRightarrow}\isanewline}%
\SNIP{definition:OclAsTypeParameter---6}{%
\ \ \ \ \ \ \ \ \ \ \ \ \ \ \ \ \ \ \ \ \ \ \ \ \ \ mk\isactrlsub P\isactrlsub a\isactrlsub r\isactrlsub a\isactrlsub m\isactrlsub e\isactrlsub t\isactrlsub e\isactrlsub r\ oid\ a\ b\ c\ {\isacharbar}{\kern0pt}\isanewline}%
\SNIP{definition:OclAsTypeParameter---7}{%
\ \ \ \ \ \ \ \ \ \ \ \ \ \ \ \ \ \ \ \ \ \ \ in\isactrlsub B\isactrlsub o\isactrlsub o\isactrlsub l\isactrlsub e\isactrlsub a\isactrlsub n\isactrlsub P\isactrlsub a\isactrlsub r\isactrlsub a\isactrlsub m\isactrlsub e\isactrlsub t\isactrlsub e\isactrlsub r\ {\isacharparenleft}{\kern0pt}mk\isactrlsub B\isactrlsub o\isactrlsub o\isactrlsub l\isactrlsub e\isactrlsub a\isactrlsub n\isactrlsub P\isactrlsub a\isactrlsub r\isactrlsub a\isactrlsub m\isactrlsub e\isactrlsub t\isactrlsub e\isactrlsub r\ oid\ a\ b\ c\ {\isacharunderscore}{\kern0pt}{\isacharparenright}{\kern0pt}\ {\isasymRightarrow}\isanewline}%
\SNIP{definition:OclAsTypeParameter---8}{%
\ \ \ \ \ \ \ \ \ \ \ \ \ \ \ \ \ \ \ \ \ \ \ \ \ \ mk\isactrlsub P\isactrlsub a\isactrlsub r\isactrlsub a\isactrlsub m\isactrlsub e\isactrlsub t\isactrlsub e\isactrlsub r\ oid\ a\ b\ c{\isasymrfloor}{\isacharparenright}{\kern0pt}{\isachardoublequoteclose}}%
\SNIP{definition:OclAsTypeNumericParameter---0}{%
\setisabellecontext{Brake{\isacharunderscore}{\kern0pt}System}%
\isakeywordONE{definition}\isamarkupfalse%
\ OclAsType\isactrlsub N\isactrlsub u\isactrlsub m\isactrlsub e\isactrlsub r\isactrlsub i\isactrlsub c\isactrlsub P\isactrlsub a\isactrlsub r\isactrlsub a\isactrlsub m\isactrlsub e\isactrlsub t\isactrlsub e\isactrlsub r{\isacharunderscore}{\kern0pt}{\isasymAA}\ {\isacharcolon}{\kern0pt}{\isacharcolon}{\kern0pt}\ {\isachardoublequoteopen}{\isasymAA}\ {\isasymRightarrow}\ {\isasymlangle}{\isasymT}\isactrlsub N\isactrlsub u\isactrlsub m\isactrlsub e\isactrlsub r\isactrlsub i\isactrlsub c\isactrlsub P\isactrlsub a\isactrlsub r\isactrlsub a\isactrlsub m\isactrlsub e\isactrlsub t\isactrlsub e\isactrlsub r{\isasymrangle}\isactrlsub {\isasymbottom}{\isachardoublequoteclose}\ \isakeywordTWO{where}\isanewline}%
\SNIP{definition:OclAsTypeNumericParameter---1}{%
\ \ {\isachardoublequoteopen}OclAsType\isactrlsub N\isactrlsub u\isactrlsub m\isactrlsub e\isactrlsub r\isactrlsub i\isactrlsub c\isactrlsub P\isactrlsub a\isactrlsub r\isactrlsub a\isactrlsub m\isactrlsub e\isactrlsub t\isactrlsub e\isactrlsub r{\isacharunderscore}{\kern0pt}{\isasymAA}\ {\isasymequiv}\isanewline}%
\SNIP{definition:OclAsTypeNumericParameter---2}{%
\ \ \ \ {\isacharparenleft}{\kern0pt}{\isasymlambda}\ u{\isacharcolon}{\kern0pt}{\isacharcolon}{\kern0pt}{\isasymAA}{\isachardot}{\kern0pt}\ {\isasymlfloor}case\ u\ of\ in\isactrlsub N\isactrlsub u\isactrlsub m\isactrlsub e\isactrlsub r\isactrlsub i\isactrlsub c\isactrlsub P\isactrlsub a\isactrlsub r\isactrlsub a\isactrlsub m\isactrlsub e\isactrlsub t\isactrlsub e\isactrlsub r\ {\isacharparenleft}{\kern0pt}v{\isacharcolon}{\kern0pt}{\isacharcolon}{\kern0pt}{\isasymT}\isactrlsub N\isactrlsub u\isactrlsub m\isactrlsub e\isactrlsub r\isactrlsub i\isactrlsub c\isactrlsub P\isactrlsub a\isactrlsub r\isactrlsub a\isactrlsub m\isactrlsub e\isactrlsub t\isactrlsub e\isactrlsub r{\isacharparenright}{\kern0pt}\ {\isasymRightarrow}\ v{\isasymrfloor}{\isacharparenright}{\kern0pt}{\isachardoublequoteclose}}%
\SNIP{definition:OclAsTypeStringParameter---0}{%
\setisabellecontext{Brake{\isacharunderscore}{\kern0pt}System}%
\isakeywordONE{definition}\isamarkupfalse%
\ OclAsType\isactrlsub S\isactrlsub t\isactrlsub r\isactrlsub i\isactrlsub n\isactrlsub g\isactrlsub P\isactrlsub a\isactrlsub r\isactrlsub a\isactrlsub m\isactrlsub e\isactrlsub t\isactrlsub e\isactrlsub r{\isacharunderscore}{\kern0pt}{\isasymAA}\ {\isacharcolon}{\kern0pt}{\isacharcolon}{\kern0pt}\ {\isachardoublequoteopen}{\isasymAA}\ {\isasymRightarrow}\ {\isasymlangle}{\isasymT}\isactrlsub S\isactrlsub t\isactrlsub r\isactrlsub i\isactrlsub n\isactrlsub g\isactrlsub P\isactrlsub a\isactrlsub r\isactrlsub a\isactrlsub m\isactrlsub e\isactrlsub t\isactrlsub e\isactrlsub r{\isasymrangle}\isactrlsub {\isasymbottom}{\isachardoublequoteclose}\ \isakeywordTWO{where}\isanewline}%
\SNIP{definition:OclAsTypeStringParameter---1}{%
\ \ {\isachardoublequoteopen}OclAsType\isactrlsub S\isactrlsub t\isactrlsub r\isactrlsub i\isactrlsub n\isactrlsub g\isactrlsub P\isactrlsub a\isactrlsub r\isactrlsub a\isactrlsub m\isactrlsub e\isactrlsub t\isactrlsub e\isactrlsub r{\isacharunderscore}{\kern0pt}{\isasymAA}\ {\isasymequiv}\isanewline}%
\SNIP{definition:OclAsTypeStringParameter---2}{%
\ \ \ \ {\isacharparenleft}{\kern0pt}{\isasymlambda}\ u{\isacharcolon}{\kern0pt}{\isacharcolon}{\kern0pt}{\isasymAA}{\isachardot}{\kern0pt}\ {\isasymlfloor}case\ u\ of\ in\isactrlsub S\isactrlsub t\isactrlsub r\isactrlsub i\isactrlsub n\isactrlsub g\isactrlsub P\isactrlsub a\isactrlsub r\isactrlsub a\isactrlsub m\isactrlsub e\isactrlsub t\isactrlsub e\isactrlsub r\ {\isacharparenleft}{\kern0pt}v{\isacharcolon}{\kern0pt}{\isacharcolon}{\kern0pt}{\isasymT}\isactrlsub S\isactrlsub t\isactrlsub r\isactrlsub i\isactrlsub n\isactrlsub g\isactrlsub P\isactrlsub a\isactrlsub r\isactrlsub a\isactrlsub m\isactrlsub e\isactrlsub t\isactrlsub e\isactrlsub r{\isacharparenright}{\kern0pt}\ {\isasymRightarrow}\ v{\isasymrfloor}{\isacharparenright}{\kern0pt}{\isachardoublequoteclose}}%
\SNIP{definition:OclAsTypeBooleanParameter---0}{%
\setisabellecontext{Brake{\isacharunderscore}{\kern0pt}System}%
\isakeywordONE{definition}\isamarkupfalse%
\ OclAsType\isactrlsub B\isactrlsub o\isactrlsub o\isactrlsub l\isactrlsub e\isactrlsub a\isactrlsub n\isactrlsub P\isactrlsub a\isactrlsub r\isactrlsub a\isactrlsub m\isactrlsub e\isactrlsub t\isactrlsub e\isactrlsub r{\isacharunderscore}{\kern0pt}{\isasymAA}\ {\isacharcolon}{\kern0pt}{\isacharcolon}{\kern0pt}\ {\isachardoublequoteopen}{\isasymAA}\ {\isasymRightarrow}\ {\isasymlangle}{\isasymT}\isactrlsub B\isactrlsub o\isactrlsub o\isactrlsub l\isactrlsub e\isactrlsub a\isactrlsub n\isactrlsub P\isactrlsub a\isactrlsub r\isactrlsub a\isactrlsub m\isactrlsub e\isactrlsub t\isactrlsub e\isactrlsub r{\isasymrangle}\isactrlsub {\isasymbottom}{\isachardoublequoteclose}\ \isakeywordTWO{where}\isanewline}%
\SNIP{definition:OclAsTypeBooleanParameter---1}{%
\ \ {\isachardoublequoteopen}OclAsType\isactrlsub B\isactrlsub o\isactrlsub o\isactrlsub l\isactrlsub e\isactrlsub a\isactrlsub n\isactrlsub P\isactrlsub a\isactrlsub r\isactrlsub a\isactrlsub m\isactrlsub e\isactrlsub t\isactrlsub e\isactrlsub r{\isacharunderscore}{\kern0pt}{\isasymAA}\ {\isasymequiv}\isanewline}%
\SNIP{definition:OclAsTypeBooleanParameter---2}{%
\ \ \ \ {\isacharparenleft}{\kern0pt}{\isasymlambda}\ u{\isacharcolon}{\kern0pt}{\isacharcolon}{\kern0pt}{\isasymAA}{\isachardot}{\kern0pt}\ {\isasymlfloor}case\ u\ of\ in\isactrlsub B\isactrlsub o\isactrlsub o\isactrlsub l\isactrlsub e\isactrlsub a\isactrlsub n\isactrlsub P\isactrlsub a\isactrlsub r\isactrlsub a\isactrlsub m\isactrlsub e\isactrlsub t\isactrlsub e\isactrlsub r\ {\isacharparenleft}{\kern0pt}v{\isacharcolon}{\kern0pt}{\isacharcolon}{\kern0pt}{\isasymT}\isactrlsub B\isactrlsub o\isactrlsub o\isactrlsub l\isactrlsub e\isactrlsub a\isactrlsub n\isactrlsub P\isactrlsub a\isactrlsub r\isactrlsub a\isactrlsub m\isactrlsub e\isactrlsub t\isactrlsub e\isactrlsub r{\isacharparenright}{\kern0pt}\ {\isasymRightarrow}\ v{\isasymrfloor}{\isacharparenright}{\kern0pt}{\isachardoublequoteclose}}%
\SNIP{lemmas:--0}{%
\setisabellecontext{Brake{\isacharunderscore}{\kern0pt}System}%
\isakeywordONE{lemmas}\isamarkupfalse%
\ {\isacharbrackleft}{\kern0pt}simp{\isacharbrackright}{\kern0pt}\ {\isacharequal}{\kern0pt}\isanewline}%
\SNIP{lemmas:--1}{%
\ \ OclAsType\isactrlsub B\isactrlsub r\isactrlsub a\isactrlsub k\isactrlsub e\isactrlsub S\isactrlsub y\isactrlsub s\isactrlsub t\isactrlsub e\isactrlsub m{\isacharunderscore}{\kern0pt}{\isasymAA}{\isacharunderscore}{\kern0pt}def\ OclAsType\isactrlsub B\isactrlsub r\isactrlsub a\isactrlsub k\isactrlsub e\isactrlsub C\isactrlsub o\isactrlsub m\isactrlsub p\isactrlsub o\isactrlsub n\isactrlsub e\isactrlsub n\isactrlsub t{\isacharunderscore}{\kern0pt}{\isasymAA}{\isacharunderscore}{\kern0pt}def\isanewline}%
\SNIP{lemmas:--2}{%
\ \ OclAsType\isactrlsub A\isactrlsub B\isactrlsub S\isactrlsub S\isactrlsub e\isactrlsub n\isactrlsub s\isactrlsub o\isactrlsub r{\isacharunderscore}{\kern0pt}{\isasymAA}{\isacharunderscore}{\kern0pt}def\ OclAsType\isactrlsub B\isactrlsub r\isactrlsub a\isactrlsub k\isactrlsub e\isactrlsub C\isactrlsub a\isactrlsub l\isactrlsub i\isactrlsub p\isactrlsub e\isactrlsub r{\isacharunderscore}{\kern0pt}{\isasymAA}{\isacharunderscore}{\kern0pt}def\isanewline}%
\SNIP{lemmas:--3}{%
\ \ OclAsType\isactrlsub B\isactrlsub r\isactrlsub a\isactrlsub k\isactrlsub e\isactrlsub H\isactrlsub o\isactrlsub s\isactrlsub e{\isacharunderscore}{\kern0pt}{\isasymAA}{\isacharunderscore}{\kern0pt}def\ OclAsType\isactrlsub B\isactrlsub r\isactrlsub a\isactrlsub k\isactrlsub e\isactrlsub D\isactrlsub i\isactrlsub s\isactrlsub k{\isacharunderscore}{\kern0pt}{\isasymAA}{\isacharunderscore}{\kern0pt}def\isanewline}%
\SNIP{lemmas:--4}{%
\ \ OclAsType\isactrlsub B\isactrlsub r\isactrlsub a\isactrlsub k\isactrlsub e\isactrlsub P\isactrlsub a\isactrlsub d{\isacharunderscore}{\kern0pt}{\isasymAA}{\isacharunderscore}{\kern0pt}def\ OclAsType\isactrlsub C\isactrlsub A\isactrlsub D\isactrlsub {\isacharunderscore}{\kern0pt}\isactrlsub M\isactrlsub o\isactrlsub d\isactrlsub e\isactrlsub l{\isacharunderscore}{\kern0pt}{\isasymAA}{\isacharunderscore}{\kern0pt}def\isanewline}%
\SNIP{lemmas:--5}{%
\ \ OclAsType\isactrlsub N\isactrlsub a\isactrlsub m\isactrlsub e\isactrlsub s\isactrlsub p\isactrlsub a\isactrlsub c\isactrlsub e{\isacharunderscore}{\kern0pt}{\isasymAA}{\isacharunderscore}{\kern0pt}def\ OclAsType\isactrlsub P\isactrlsub a\isactrlsub r\isactrlsub a\isactrlsub m\isactrlsub e\isactrlsub t\isactrlsub e\isactrlsub r{\isacharunderscore}{\kern0pt}{\isasymAA}{\isacharunderscore}{\kern0pt}def\isanewline}%
\SNIP{lemmas:--6}{%
\ \ OclAsType\isactrlsub N\isactrlsub u\isactrlsub m\isactrlsub e\isactrlsub r\isactrlsub i\isactrlsub c\isactrlsub P\isactrlsub a\isactrlsub r\isactrlsub a\isactrlsub m\isactrlsub e\isactrlsub t\isactrlsub e\isactrlsub r{\isacharunderscore}{\kern0pt}{\isasymAA}{\isacharunderscore}{\kern0pt}def\ OclAsType\isactrlsub S\isactrlsub t\isactrlsub r\isactrlsub i\isactrlsub n\isactrlsub g\isactrlsub P\isactrlsub a\isactrlsub r\isactrlsub a\isactrlsub m\isactrlsub e\isactrlsub t\isactrlsub e\isactrlsub r{\isacharunderscore}{\kern0pt}{\isasymAA}{\isacharunderscore}{\kern0pt}def\isanewline}%
\SNIP{lemmas:--7}{%
\ \ OclAsType\isactrlsub B\isactrlsub o\isactrlsub o\isactrlsub l\isactrlsub e\isactrlsub a\isactrlsub n\isactrlsub P\isactrlsub a\isactrlsub r\isactrlsub a\isactrlsub m\isactrlsub e\isactrlsub t\isactrlsub e\isactrlsub r{\isacharunderscore}{\kern0pt}{\isasymAA}{\isacharunderscore}{\kern0pt}def}%
\SNIP{lemma:OclAsTypeBrakeSystem---some-0}{%
\setisabellecontext{Brake{\isacharunderscore}{\kern0pt}System}%
\isakeywordONE{lemma}\isamarkupfalse%
\ OclAsType\isactrlsub B\isactrlsub r\isactrlsub a\isactrlsub k\isactrlsub e\isactrlsub S\isactrlsub y\isactrlsub s\isactrlsub t\isactrlsub e\isactrlsub m{\isacharunderscore}{\kern0pt}{\isasymAA}{\isacharunderscore}{\kern0pt}some{\isacharcolon}{\kern0pt}\isanewline}%
\SNIP{lemma:OclAsTypeBrakeSystem---some-1}{%
\ \ \isakeywordTWO{fixes}\ x\ {\isacharcolon}{\kern0pt}{\isacharcolon}{\kern0pt}\ {\isachardoublequoteopen}{\isasymAA}{\isachardoublequoteclose}\isanewline}%
\SNIP{lemma:OclAsTypeBrakeSystem---some-2}{%
\ \ \isakeywordTWO{shows}\ {\isachardoublequoteopen}OclAsType\isactrlsub B\isactrlsub r\isactrlsub a\isactrlsub k\isactrlsub e\isactrlsub S\isactrlsub y\isactrlsub s\isactrlsub t\isactrlsub e\isactrlsub m{\isacharunderscore}{\kern0pt}{\isasymAA}\ x\ {\isasymnoteq}\ None{\isachardoublequoteclose}\isadelimproof
\endisadelimproof
\isanewline}%
\SNIP{lemma:OclAsTypeBrakeSystem---some-3}{%
\isadelimproof
\ \ \endisadelimproof
\isatagproof
\isakeywordONE{by}\isamarkupfalse%
\ simp\endisatagproof
\isadelimproof
\endisadelimproof
}%
\SNIP{lemma:OclAsTypeBrakeComponent---some-0}{%
\setisabellecontext{Brake{\isacharunderscore}{\kern0pt}System}%
\isakeywordONE{lemma}\isamarkupfalse%
\ OclAsType\isactrlsub B\isactrlsub r\isactrlsub a\isactrlsub k\isactrlsub e\isactrlsub C\isactrlsub o\isactrlsub m\isactrlsub p\isactrlsub o\isactrlsub n\isactrlsub e\isactrlsub n\isactrlsub t{\isacharunderscore}{\kern0pt}{\isasymAA}{\isacharunderscore}{\kern0pt}some{\isacharcolon}{\kern0pt}\isanewline}%
\SNIP{lemma:OclAsTypeBrakeComponent---some-1}{%
\ \ \isakeywordTWO{fixes}\ x\ {\isacharcolon}{\kern0pt}{\isacharcolon}{\kern0pt}\ {\isachardoublequoteopen}{\isasymAA}{\isachardoublequoteclose}\isanewline}%
\SNIP{lemma:OclAsTypeBrakeComponent---some-2}{%
\ \ \isakeywordTWO{shows}\ {\isachardoublequoteopen}OclAsType\isactrlsub B\isactrlsub r\isactrlsub a\isactrlsub k\isactrlsub e\isactrlsub C\isactrlsub o\isactrlsub m\isactrlsub p\isactrlsub o\isactrlsub n\isactrlsub e\isactrlsub n\isactrlsub t{\isacharunderscore}{\kern0pt}{\isasymAA}\ x\ {\isasymnoteq}\ None{\isachardoublequoteclose}\isadelimproof
\endisadelimproof
\isanewline}%
\SNIP{lemma:OclAsTypeBrakeComponent---some-3}{%
\isadelimproof
\ \ \endisadelimproof
\isatagproof
\isakeywordONE{by}\isamarkupfalse%
\ simp\endisatagproof
\isadelimproof
\endisadelimproof
}%
\SNIP{lemma:OclAsTypeABSSensor---some-0}{%
\setisabellecontext{Brake{\isacharunderscore}{\kern0pt}System}%
\isakeywordONE{lemma}\isamarkupfalse%
\ OclAsType\isactrlsub A\isactrlsub B\isactrlsub S\isactrlsub S\isactrlsub e\isactrlsub n\isactrlsub s\isactrlsub o\isactrlsub r{\isacharunderscore}{\kern0pt}{\isasymAA}{\isacharunderscore}{\kern0pt}some{\isacharcolon}{\kern0pt}\isanewline}%
\SNIP{lemma:OclAsTypeABSSensor---some-1}{%
\ \ \isakeywordTWO{fixes}\ x\ {\isacharcolon}{\kern0pt}{\isacharcolon}{\kern0pt}\ {\isachardoublequoteopen}{\isasymAA}{\isachardoublequoteclose}\isanewline}%
\SNIP{lemma:OclAsTypeABSSensor---some-2}{%
\ \ \isakeywordTWO{shows}\ {\isachardoublequoteopen}OclAsType\isactrlsub A\isactrlsub B\isactrlsub S\isactrlsub S\isactrlsub e\isactrlsub n\isactrlsub s\isactrlsub o\isactrlsub r{\isacharunderscore}{\kern0pt}{\isasymAA}\ x\ {\isasymnoteq}\ None{\isachardoublequoteclose}\isadelimproof
\endisadelimproof
\isanewline}%
\SNIP{lemma:OclAsTypeABSSensor---some-3}{%
\isadelimproof
\ \ \endisadelimproof
\isatagproof
\isakeywordONE{by}\isamarkupfalse%
\ simp\endisatagproof
\isadelimproof
\endisadelimproof
}%
\SNIP{lemma:OclAsTypeBrakeCaliper---some-0}{%
\setisabellecontext{Brake{\isacharunderscore}{\kern0pt}System}%
\isakeywordONE{lemma}\isamarkupfalse%
\ OclAsType\isactrlsub B\isactrlsub r\isactrlsub a\isactrlsub k\isactrlsub e\isactrlsub C\isactrlsub a\isactrlsub l\isactrlsub i\isactrlsub p\isactrlsub e\isactrlsub r{\isacharunderscore}{\kern0pt}{\isasymAA}{\isacharunderscore}{\kern0pt}some{\isacharcolon}{\kern0pt}\isanewline}%
\SNIP{lemma:OclAsTypeBrakeCaliper---some-1}{%
\ \ \isakeywordTWO{fixes}\ x\ {\isacharcolon}{\kern0pt}{\isacharcolon}{\kern0pt}\ {\isachardoublequoteopen}{\isasymAA}{\isachardoublequoteclose}\isanewline}%
\SNIP{lemma:OclAsTypeBrakeCaliper---some-2}{%
\ \ \isakeywordTWO{shows}\ {\isachardoublequoteopen}OclAsType\isactrlsub B\isactrlsub r\isactrlsub a\isactrlsub k\isactrlsub e\isactrlsub C\isactrlsub a\isactrlsub l\isactrlsub i\isactrlsub p\isactrlsub e\isactrlsub r{\isacharunderscore}{\kern0pt}{\isasymAA}\ x\ {\isasymnoteq}\ None{\isachardoublequoteclose}\isadelimproof
\endisadelimproof
\isanewline}%
\SNIP{lemma:OclAsTypeBrakeCaliper---some-3}{%
\isadelimproof
\ \ \endisadelimproof
\isatagproof
\isakeywordONE{by}\isamarkupfalse%
\ simp\endisatagproof
\isadelimproof
\endisadelimproof
}%
\SNIP{lemma:OclAsTypeBrakeHose---some-0}{%
\setisabellecontext{Brake{\isacharunderscore}{\kern0pt}System}%
\isakeywordONE{lemma}\isamarkupfalse%
\ OclAsType\isactrlsub B\isactrlsub r\isactrlsub a\isactrlsub k\isactrlsub e\isactrlsub H\isactrlsub o\isactrlsub s\isactrlsub e{\isacharunderscore}{\kern0pt}{\isasymAA}{\isacharunderscore}{\kern0pt}some{\isacharcolon}{\kern0pt}\isanewline}%
\SNIP{lemma:OclAsTypeBrakeHose---some-1}{%
\ \ \isakeywordTWO{fixes}\ x\ {\isacharcolon}{\kern0pt}{\isacharcolon}{\kern0pt}\ {\isachardoublequoteopen}{\isasymAA}{\isachardoublequoteclose}\isanewline}%
\SNIP{lemma:OclAsTypeBrakeHose---some-2}{%
\ \ \isakeywordTWO{shows}\ {\isachardoublequoteopen}OclAsType\isactrlsub B\isactrlsub r\isactrlsub a\isactrlsub k\isactrlsub e\isactrlsub H\isactrlsub o\isactrlsub s\isactrlsub e{\isacharunderscore}{\kern0pt}{\isasymAA}\ x\ {\isasymnoteq}\ None{\isachardoublequoteclose}\isadelimproof
\endisadelimproof
\isanewline}%
\SNIP{lemma:OclAsTypeBrakeHose---some-3}{%
\isadelimproof
\ \ \endisadelimproof
\isatagproof
\isakeywordONE{by}\isamarkupfalse%
\ simp\endisatagproof
\isadelimproof
\endisadelimproof
}%
\SNIP{lemma:OclAsTypeBrakeDisk---some-0}{%
\setisabellecontext{Brake{\isacharunderscore}{\kern0pt}System}%
\isakeywordONE{lemma}\isamarkupfalse%
\ OclAsType\isactrlsub B\isactrlsub r\isactrlsub a\isactrlsub k\isactrlsub e\isactrlsub D\isactrlsub i\isactrlsub s\isactrlsub k{\isacharunderscore}{\kern0pt}{\isasymAA}{\isacharunderscore}{\kern0pt}some{\isacharcolon}{\kern0pt}\isanewline}%
\SNIP{lemma:OclAsTypeBrakeDisk---some-1}{%
\ \ \isakeywordTWO{fixes}\ x\ {\isacharcolon}{\kern0pt}{\isacharcolon}{\kern0pt}\ {\isachardoublequoteopen}{\isasymAA}{\isachardoublequoteclose}\isanewline}%
\SNIP{lemma:OclAsTypeBrakeDisk---some-2}{%
\ \ \isakeywordTWO{shows}\ {\isachardoublequoteopen}OclAsType\isactrlsub B\isactrlsub r\isactrlsub a\isactrlsub k\isactrlsub e\isactrlsub D\isactrlsub i\isactrlsub s\isactrlsub k{\isacharunderscore}{\kern0pt}{\isasymAA}\ x\ {\isasymnoteq}\ None{\isachardoublequoteclose}\isadelimproof
\endisadelimproof
\isanewline}%
\SNIP{lemma:OclAsTypeBrakeDisk---some-3}{%
\isadelimproof
\ \ \endisadelimproof
\isatagproof
\isakeywordONE{by}\isamarkupfalse%
\ simp\endisatagproof
\isadelimproof
\endisadelimproof
}%
\SNIP{lemma:OclAsTypeBrakePad---some-0}{%
\setisabellecontext{Brake{\isacharunderscore}{\kern0pt}System}%
\isakeywordONE{lemma}\isamarkupfalse%
\ OclAsType\isactrlsub B\isactrlsub r\isactrlsub a\isactrlsub k\isactrlsub e\isactrlsub P\isactrlsub a\isactrlsub d{\isacharunderscore}{\kern0pt}{\isasymAA}{\isacharunderscore}{\kern0pt}some{\isacharcolon}{\kern0pt}\isanewline}%
\SNIP{lemma:OclAsTypeBrakePad---some-1}{%
\ \ \isakeywordTWO{fixes}\ x\ {\isacharcolon}{\kern0pt}{\isacharcolon}{\kern0pt}\ {\isachardoublequoteopen}{\isasymAA}{\isachardoublequoteclose}\isanewline}%
\SNIP{lemma:OclAsTypeBrakePad---some-2}{%
\ \ \isakeywordTWO{shows}\ {\isachardoublequoteopen}OclAsType\isactrlsub B\isactrlsub r\isactrlsub a\isactrlsub k\isactrlsub e\isactrlsub P\isactrlsub a\isactrlsub d{\isacharunderscore}{\kern0pt}{\isasymAA}\ x\ {\isasymnoteq}\ None{\isachardoublequoteclose}\isadelimproof
\endisadelimproof
\isanewline}%
\SNIP{lemma:OclAsTypeBrakePad---some-3}{%
\isadelimproof
\ \ \endisadelimproof
\isatagproof
\isakeywordONE{by}\isamarkupfalse%
\ simp\endisatagproof
\isadelimproof
\endisadelimproof
}%
\SNIP{lemma:OclAsTypeCAD-Model---some-0}{%
\setisabellecontext{Brake{\isacharunderscore}{\kern0pt}System}%
\isakeywordONE{lemma}\isamarkupfalse%
\ OclAsType\isactrlsub C\isactrlsub A\isactrlsub D\isactrlsub {\isacharunderscore}{\kern0pt}\isactrlsub M\isactrlsub o\isactrlsub d\isactrlsub e\isactrlsub l{\isacharunderscore}{\kern0pt}{\isasymAA}{\isacharunderscore}{\kern0pt}some{\isacharcolon}{\kern0pt}\isanewline}%
\SNIP{lemma:OclAsTypeCAD-Model---some-1}{%
\ \ \isakeywordTWO{fixes}\ x\ {\isacharcolon}{\kern0pt}{\isacharcolon}{\kern0pt}\ {\isachardoublequoteopen}{\isasymAA}{\isachardoublequoteclose}\isanewline}%
\SNIP{lemma:OclAsTypeCAD-Model---some-2}{%
\ \ \isakeywordTWO{shows}\ {\isachardoublequoteopen}OclAsType\isactrlsub C\isactrlsub A\isactrlsub D\isactrlsub {\isacharunderscore}{\kern0pt}\isactrlsub M\isactrlsub o\isactrlsub d\isactrlsub e\isactrlsub l{\isacharunderscore}{\kern0pt}{\isasymAA}\ x\ {\isasymnoteq}\ None{\isachardoublequoteclose}\isadelimproof
\endisadelimproof
\isanewline}%
\SNIP{lemma:OclAsTypeCAD-Model---some-3}{%
\isadelimproof
\ \ \endisadelimproof
\isatagproof
\isakeywordONE{by}\isamarkupfalse%
\ simp\endisatagproof
\isadelimproof
\endisadelimproof
}%
\SNIP{lemma:OclAsTypeNamespace---some-0}{%
\setisabellecontext{Brake{\isacharunderscore}{\kern0pt}System}%
\isakeywordONE{lemma}\isamarkupfalse%
\ OclAsType\isactrlsub N\isactrlsub a\isactrlsub m\isactrlsub e\isactrlsub s\isactrlsub p\isactrlsub a\isactrlsub c\isactrlsub e{\isacharunderscore}{\kern0pt}{\isasymAA}{\isacharunderscore}{\kern0pt}some{\isacharcolon}{\kern0pt}\isanewline}%
\SNIP{lemma:OclAsTypeNamespace---some-1}{%
\ \ \isakeywordTWO{fixes}\ x\ {\isacharcolon}{\kern0pt}{\isacharcolon}{\kern0pt}\ {\isachardoublequoteopen}{\isasymAA}{\isachardoublequoteclose}\isanewline}%
\SNIP{lemma:OclAsTypeNamespace---some-2}{%
\ \ \isakeywordTWO{shows}\ {\isachardoublequoteopen}OclAsType\isactrlsub N\isactrlsub a\isactrlsub m\isactrlsub e\isactrlsub s\isactrlsub p\isactrlsub a\isactrlsub c\isactrlsub e{\isacharunderscore}{\kern0pt}{\isasymAA}\ x\ {\isasymnoteq}\ None{\isachardoublequoteclose}\isadelimproof
\endisadelimproof
\isanewline}%
\SNIP{lemma:OclAsTypeNamespace---some-3}{%
\isadelimproof
\ \ \endisadelimproof
\isatagproof
\isakeywordONE{by}\isamarkupfalse%
\ simp\endisatagproof
\isadelimproof
\endisadelimproof
}%
\SNIP{lemma:OclAsTypeParameter---some-0}{%
\setisabellecontext{Brake{\isacharunderscore}{\kern0pt}System}%
\isakeywordONE{lemma}\isamarkupfalse%
\ OclAsType\isactrlsub P\isactrlsub a\isactrlsub r\isactrlsub a\isactrlsub m\isactrlsub e\isactrlsub t\isactrlsub e\isactrlsub r{\isacharunderscore}{\kern0pt}{\isasymAA}{\isacharunderscore}{\kern0pt}some{\isacharcolon}{\kern0pt}\isanewline}%
\SNIP{lemma:OclAsTypeParameter---some-1}{%
\ \ \isakeywordTWO{fixes}\ x\ {\isacharcolon}{\kern0pt}{\isacharcolon}{\kern0pt}\ {\isachardoublequoteopen}{\isasymAA}{\isachardoublequoteclose}\isanewline}%
\SNIP{lemma:OclAsTypeParameter---some-2}{%
\ \ \isakeywordTWO{shows}\ {\isachardoublequoteopen}OclAsType\isactrlsub P\isactrlsub a\isactrlsub r\isactrlsub a\isactrlsub m\isactrlsub e\isactrlsub t\isactrlsub e\isactrlsub r{\isacharunderscore}{\kern0pt}{\isasymAA}\ x\ {\isasymnoteq}\ None{\isachardoublequoteclose}\isadelimproof
\endisadelimproof
\isanewline}%
\SNIP{lemma:OclAsTypeParameter---some-3}{%
\isadelimproof
\ \ \endisadelimproof
\isatagproof
\isakeywordONE{by}\isamarkupfalse%
\ simp\endisatagproof
\isadelimproof
\endisadelimproof
}%
\SNIP{lemma:OclAsTypeNumericParameter---some-0}{%
\setisabellecontext{Brake{\isacharunderscore}{\kern0pt}System}%
\isakeywordONE{lemma}\isamarkupfalse%
\ OclAsType\isactrlsub N\isactrlsub u\isactrlsub m\isactrlsub e\isactrlsub r\isactrlsub i\isactrlsub c\isactrlsub P\isactrlsub a\isactrlsub r\isactrlsub a\isactrlsub m\isactrlsub e\isactrlsub t\isactrlsub e\isactrlsub r{\isacharunderscore}{\kern0pt}{\isasymAA}{\isacharunderscore}{\kern0pt}some{\isacharcolon}{\kern0pt}\isanewline}%
\SNIP{lemma:OclAsTypeNumericParameter---some-1}{%
\ \ \isakeywordTWO{fixes}\ x\ {\isacharcolon}{\kern0pt}{\isacharcolon}{\kern0pt}\ {\isachardoublequoteopen}{\isasymAA}{\isachardoublequoteclose}\isanewline}%
\SNIP{lemma:OclAsTypeNumericParameter---some-2}{%
\ \ \isakeywordTWO{shows}\ {\isachardoublequoteopen}OclAsType\isactrlsub N\isactrlsub u\isactrlsub m\isactrlsub e\isactrlsub r\isactrlsub i\isactrlsub c\isactrlsub P\isactrlsub a\isactrlsub r\isactrlsub a\isactrlsub m\isactrlsub e\isactrlsub t\isactrlsub e\isactrlsub r{\isacharunderscore}{\kern0pt}{\isasymAA}\ x\ {\isasymnoteq}\ None{\isachardoublequoteclose}\isadelimproof
\endisadelimproof
\isanewline}%
\SNIP{lemma:OclAsTypeNumericParameter---some-3}{%
\isadelimproof
\ \ \endisadelimproof
\isatagproof
\isakeywordONE{by}\isamarkupfalse%
\ simp\endisatagproof
\isadelimproof
\endisadelimproof
}%
\SNIP{lemma:OclAsTypeStringParameter---some-0}{%
\setisabellecontext{Brake{\isacharunderscore}{\kern0pt}System}%
\isakeywordONE{lemma}\isamarkupfalse%
\ OclAsType\isactrlsub S\isactrlsub t\isactrlsub r\isactrlsub i\isactrlsub n\isactrlsub g\isactrlsub P\isactrlsub a\isactrlsub r\isactrlsub a\isactrlsub m\isactrlsub e\isactrlsub t\isactrlsub e\isactrlsub r{\isacharunderscore}{\kern0pt}{\isasymAA}{\isacharunderscore}{\kern0pt}some{\isacharcolon}{\kern0pt}\isanewline}%
\SNIP{lemma:OclAsTypeStringParameter---some-1}{%
\ \ \isakeywordTWO{fixes}\ x\ {\isacharcolon}{\kern0pt}{\isacharcolon}{\kern0pt}\ {\isachardoublequoteopen}{\isasymAA}{\isachardoublequoteclose}\isanewline}%
\SNIP{lemma:OclAsTypeStringParameter---some-2}{%
\ \ \isakeywordTWO{shows}\ {\isachardoublequoteopen}OclAsType\isactrlsub S\isactrlsub t\isactrlsub r\isactrlsub i\isactrlsub n\isactrlsub g\isactrlsub P\isactrlsub a\isactrlsub r\isactrlsub a\isactrlsub m\isactrlsub e\isactrlsub t\isactrlsub e\isactrlsub r{\isacharunderscore}{\kern0pt}{\isasymAA}\ x\ {\isasymnoteq}\ None{\isachardoublequoteclose}\isadelimproof
\endisadelimproof
\isanewline}%
\SNIP{lemma:OclAsTypeStringParameter---some-3}{%
\isadelimproof
\ \ \endisadelimproof
\isatagproof
\isakeywordONE{by}\isamarkupfalse%
\ simp\endisatagproof
\isadelimproof
\endisadelimproof
}%
\SNIP{lemma:OclAsTypeBooleanParameter---some-0}{%
\setisabellecontext{Brake{\isacharunderscore}{\kern0pt}System}%
\isakeywordONE{lemma}\isamarkupfalse%
\ OclAsType\isactrlsub B\isactrlsub o\isactrlsub o\isactrlsub l\isactrlsub e\isactrlsub a\isactrlsub n\isactrlsub P\isactrlsub a\isactrlsub r\isactrlsub a\isactrlsub m\isactrlsub e\isactrlsub t\isactrlsub e\isactrlsub r{\isacharunderscore}{\kern0pt}{\isasymAA}{\isacharunderscore}{\kern0pt}some{\isacharcolon}{\kern0pt}\isanewline}%
\SNIP{lemma:OclAsTypeBooleanParameter---some-1}{%
\ \ \isakeywordTWO{fixes}\ x\ {\isacharcolon}{\kern0pt}{\isacharcolon}{\kern0pt}\ {\isachardoublequoteopen}{\isasymAA}{\isachardoublequoteclose}\isanewline}%
\SNIP{lemma:OclAsTypeBooleanParameter---some-2}{%
\ \ \isakeywordTWO{shows}\ {\isachardoublequoteopen}OclAsType\isactrlsub B\isactrlsub o\isactrlsub o\isactrlsub l\isactrlsub e\isactrlsub a\isactrlsub n\isactrlsub P\isactrlsub a\isactrlsub r\isactrlsub a\isactrlsub m\isactrlsub e\isactrlsub t\isactrlsub e\isactrlsub r{\isacharunderscore}{\kern0pt}{\isasymAA}\ x\ {\isasymnoteq}\ None{\isachardoublequoteclose}\isadelimproof
\endisadelimproof
\isanewline}%
\SNIP{lemma:OclAsTypeBooleanParameter---some-3}{%
\isadelimproof
\ \ \endisadelimproof
\isatagproof
\isakeywordONE{by}\isamarkupfalse%
\ simp\endisatagproof
\isadelimproof
\endisadelimproof
}%
\SNIP{overloading:OclAsTypeBrakeSystem-0}{%
\setisabellecontext{Brake{\isacharunderscore}{\kern0pt}System}%
\isakeywordONE{overloading}\isamarkupfalse%
\ OclAsType\isactrlsub B\isactrlsub r\isactrlsub a\isactrlsub k\isactrlsub e\isactrlsub S\isactrlsub y\isactrlsub s\isactrlsub t\isactrlsub e\isactrlsub m\ {\isasymequiv}\ {\isachardoublequoteopen}OclAsType\isactrlsub B\isactrlsub r\isactrlsub a\isactrlsub k\isactrlsub e\isactrlsub S\isactrlsub y\isactrlsub s\isactrlsub t\isactrlsub e\isactrlsub m\ {\isacharcolon}{\kern0pt}{\isacharcolon}{\kern0pt}\isanewline}%
\SNIP{overloading:OclAsTypeBrakeSystem-1}{%
\ \ BrakeSystem\ {\isasymRightarrow}\ BrakeSystem{\isachardoublequoteclose}\isanewline}%
\SNIP{overloading:OclAsTypeBrakeSystem-2}{%
\isakeywordTWO{begin}}%
\SNIP{definition:OclAsTypeBrakeSystem-BrakeSystem-0}{%
\setisabellecontext{Brake{\isacharunderscore}{\kern0pt}System}%
\isakeywordONE{definition}\isamarkupfalse%
\ OclAsType\isactrlsub B\isactrlsub r\isactrlsub a\isactrlsub k\isactrlsub e\isactrlsub S\isactrlsub y\isactrlsub s\isactrlsub t\isactrlsub e\isactrlsub m{\isacharunderscore}{\kern0pt}BrakeSystem{\isacharbrackleft}{\kern0pt}code{\isacharunderscore}{\kern0pt}unfold{\isacharbrackright}{\kern0pt}{\isacharcolon}{\kern0pt}\isanewline}%
\SNIP{definition:OclAsTypeBrakeSystem-BrakeSystem-1}{%
\ \ \ \ {\isachardoublequoteopen}{\isacharparenleft}{\kern0pt}X{\isacharcolon}{\kern0pt}{\isacharcolon}{\kern0pt}BrakeSystem{\isacharparenright}{\kern0pt}\ {\isachardot}{\kern0pt}oclAsType{\isacharparenleft}{\kern0pt}BrakeSystem{\isacharparenright}{\kern0pt}\ {\isasymequiv}\ X{\isachardoublequoteclose}}%
\SNIP{end:8dea1c-0}{%
\setisabellecontext{Brake{\isacharunderscore}{\kern0pt}System}%
\isakeywordTWO{end}\isamarkupfalse%
}%
\SNIP{overloading:OclAsTypeBrakeComponent-0}{%
\setisabellecontext{Brake{\isacharunderscore}{\kern0pt}System}%
\isakeywordONE{overloading}\isamarkupfalse%
\ OclAsType\isactrlsub B\isactrlsub r\isactrlsub a\isactrlsub k\isactrlsub e\isactrlsub C\isactrlsub o\isactrlsub m\isactrlsub p\isactrlsub o\isactrlsub n\isactrlsub e\isactrlsub n\isactrlsub t\ {\isasymequiv}\ {\isachardoublequoteopen}OclAsType\isactrlsub B\isactrlsub r\isactrlsub a\isactrlsub k\isactrlsub e\isactrlsub C\isactrlsub o\isactrlsub m\isactrlsub p\isactrlsub o\isactrlsub n\isactrlsub e\isactrlsub n\isactrlsub t\ {\isacharcolon}{\kern0pt}{\isacharcolon}{\kern0pt}\isanewline}%
\SNIP{overloading:OclAsTypeBrakeComponent-1}{%
\ \ BrakeComponent\ {\isasymRightarrow}\ BrakeComponent{\isachardoublequoteclose}\isanewline}%
\SNIP{overloading:OclAsTypeBrakeComponent-2}{%
\isakeywordTWO{begin}}%
\SNIP{definition:OclAsTypeBrakeComponent-BrakeComponent-0}{%
\setisabellecontext{Brake{\isacharunderscore}{\kern0pt}System}%
\isakeywordONE{definition}\isamarkupfalse%
\ OclAsType\isactrlsub B\isactrlsub r\isactrlsub a\isactrlsub k\isactrlsub e\isactrlsub C\isactrlsub o\isactrlsub m\isactrlsub p\isactrlsub o\isactrlsub n\isactrlsub e\isactrlsub n\isactrlsub t{\isacharunderscore}{\kern0pt}BrakeComponent{\isacharbrackleft}{\kern0pt}code{\isacharunderscore}{\kern0pt}unfold{\isacharbrackright}{\kern0pt}{\isacharcolon}{\kern0pt}\isanewline}%
\SNIP{definition:OclAsTypeBrakeComponent-BrakeComponent-1}{%
\ \ \ \ {\isachardoublequoteopen}{\isacharparenleft}{\kern0pt}X{\isacharcolon}{\kern0pt}{\isacharcolon}{\kern0pt}BrakeComponent{\isacharparenright}{\kern0pt}\ {\isachardot}{\kern0pt}oclAsType{\isacharparenleft}{\kern0pt}BrakeComponent{\isacharparenright}{\kern0pt}\ {\isasymequiv}\ X{\isachardoublequoteclose}}%
\SNIP{end:8dea1c-0}{%
\setisabellecontext{Brake{\isacharunderscore}{\kern0pt}System}%
\isakeywordTWO{end}\isamarkupfalse%
}%
\SNIP{overloading:OclAsTypeABSSensor-0}{%
\setisabellecontext{Brake{\isacharunderscore}{\kern0pt}System}%
\isakeywordONE{overloading}\isamarkupfalse%
\ OclAsType\isactrlsub A\isactrlsub B\isactrlsub S\isactrlsub S\isactrlsub e\isactrlsub n\isactrlsub s\isactrlsub o\isactrlsub r\ {\isasymequiv}\ {\isachardoublequoteopen}OclAsType\isactrlsub A\isactrlsub B\isactrlsub S\isactrlsub S\isactrlsub e\isactrlsub n\isactrlsub s\isactrlsub o\isactrlsub r\ {\isacharcolon}{\kern0pt}{\isacharcolon}{\kern0pt}\isanewline}%
\SNIP{overloading:OclAsTypeABSSensor-1}{%
\ \ ABSSensor\ {\isasymRightarrow}\ ABSSensor{\isachardoublequoteclose}\isanewline}%
\SNIP{overloading:OclAsTypeABSSensor-2}{%
\isakeywordTWO{begin}}%
\SNIP{definition:OclAsTypeABSSensor-ABSSensor-0}{%
\setisabellecontext{Brake{\isacharunderscore}{\kern0pt}System}%
\isakeywordONE{definition}\isamarkupfalse%
\ OclAsType\isactrlsub A\isactrlsub B\isactrlsub S\isactrlsub S\isactrlsub e\isactrlsub n\isactrlsub s\isactrlsub o\isactrlsub r{\isacharunderscore}{\kern0pt}ABSSensor{\isacharbrackleft}{\kern0pt}code{\isacharunderscore}{\kern0pt}unfold{\isacharbrackright}{\kern0pt}{\isacharcolon}{\kern0pt}\isanewline}%
\SNIP{definition:OclAsTypeABSSensor-ABSSensor-1}{%
\ \ \ \ {\isachardoublequoteopen}{\isacharparenleft}{\kern0pt}X{\isacharcolon}{\kern0pt}{\isacharcolon}{\kern0pt}ABSSensor{\isacharparenright}{\kern0pt}\ {\isachardot}{\kern0pt}oclAsType{\isacharparenleft}{\kern0pt}ABSSensor{\isacharparenright}{\kern0pt}\ {\isasymequiv}\ X{\isachardoublequoteclose}}%
\SNIP{end:8dea1c-0}{%
\setisabellecontext{Brake{\isacharunderscore}{\kern0pt}System}%
\isakeywordTWO{end}\isamarkupfalse%
}%
\SNIP{overloading:OclAsTypeBrakeCaliper-0}{%
\setisabellecontext{Brake{\isacharunderscore}{\kern0pt}System}%
\isakeywordONE{overloading}\isamarkupfalse%
\ OclAsType\isactrlsub B\isactrlsub r\isactrlsub a\isactrlsub k\isactrlsub e\isactrlsub C\isactrlsub a\isactrlsub l\isactrlsub i\isactrlsub p\isactrlsub e\isactrlsub r\ {\isasymequiv}\ {\isachardoublequoteopen}OclAsType\isactrlsub B\isactrlsub r\isactrlsub a\isactrlsub k\isactrlsub e\isactrlsub C\isactrlsub a\isactrlsub l\isactrlsub i\isactrlsub p\isactrlsub e\isactrlsub r\ {\isacharcolon}{\kern0pt}{\isacharcolon}{\kern0pt}\isanewline}%
\SNIP{overloading:OclAsTypeBrakeCaliper-1}{%
\ \ BrakeCaliper\ {\isasymRightarrow}\ BrakeCaliper{\isachardoublequoteclose}\isanewline}%
\SNIP{overloading:OclAsTypeBrakeCaliper-2}{%
\isakeywordTWO{begin}}%
\SNIP{definition:OclAsTypeBrakeCaliper-BrakeCaliper-0}{%
\setisabellecontext{Brake{\isacharunderscore}{\kern0pt}System}%
\isakeywordONE{definition}\isamarkupfalse%
\ OclAsType\isactrlsub B\isactrlsub r\isactrlsub a\isactrlsub k\isactrlsub e\isactrlsub C\isactrlsub a\isactrlsub l\isactrlsub i\isactrlsub p\isactrlsub e\isactrlsub r{\isacharunderscore}{\kern0pt}BrakeCaliper{\isacharbrackleft}{\kern0pt}code{\isacharunderscore}{\kern0pt}unfold{\isacharbrackright}{\kern0pt}{\isacharcolon}{\kern0pt}\isanewline}%
\SNIP{definition:OclAsTypeBrakeCaliper-BrakeCaliper-1}{%
\ \ \ \ {\isachardoublequoteopen}{\isacharparenleft}{\kern0pt}X{\isacharcolon}{\kern0pt}{\isacharcolon}{\kern0pt}BrakeCaliper{\isacharparenright}{\kern0pt}\ {\isachardot}{\kern0pt}oclAsType{\isacharparenleft}{\kern0pt}BrakeCaliper{\isacharparenright}{\kern0pt}\ {\isasymequiv}\ X{\isachardoublequoteclose}}%
\SNIP{end:8dea1c-0}{%
\setisabellecontext{Brake{\isacharunderscore}{\kern0pt}System}%
\isakeywordTWO{end}\isamarkupfalse%
}%
\SNIP{overloading:OclAsTypeBrakeHose-0}{%
\setisabellecontext{Brake{\isacharunderscore}{\kern0pt}System}%
\isakeywordONE{overloading}\isamarkupfalse%
\ OclAsType\isactrlsub B\isactrlsub r\isactrlsub a\isactrlsub k\isactrlsub e\isactrlsub H\isactrlsub o\isactrlsub s\isactrlsub e\ {\isasymequiv}\ {\isachardoublequoteopen}OclAsType\isactrlsub B\isactrlsub r\isactrlsub a\isactrlsub k\isactrlsub e\isactrlsub H\isactrlsub o\isactrlsub s\isactrlsub e\ {\isacharcolon}{\kern0pt}{\isacharcolon}{\kern0pt}\isanewline}%
\SNIP{overloading:OclAsTypeBrakeHose-1}{%
\ \ BrakeHose\ {\isasymRightarrow}\ BrakeHose{\isachardoublequoteclose}\isanewline}%
\SNIP{overloading:OclAsTypeBrakeHose-2}{%
\isakeywordTWO{begin}}%
\SNIP{definition:OclAsTypeBrakeHose-BrakeHose-0}{%
\setisabellecontext{Brake{\isacharunderscore}{\kern0pt}System}%
\isakeywordONE{definition}\isamarkupfalse%
\ OclAsType\isactrlsub B\isactrlsub r\isactrlsub a\isactrlsub k\isactrlsub e\isactrlsub H\isactrlsub o\isactrlsub s\isactrlsub e{\isacharunderscore}{\kern0pt}BrakeHose{\isacharbrackleft}{\kern0pt}code{\isacharunderscore}{\kern0pt}unfold{\isacharbrackright}{\kern0pt}{\isacharcolon}{\kern0pt}\isanewline}%
\SNIP{definition:OclAsTypeBrakeHose-BrakeHose-1}{%
\ \ \ \ {\isachardoublequoteopen}{\isacharparenleft}{\kern0pt}X{\isacharcolon}{\kern0pt}{\isacharcolon}{\kern0pt}BrakeHose{\isacharparenright}{\kern0pt}\ {\isachardot}{\kern0pt}oclAsType{\isacharparenleft}{\kern0pt}BrakeHose{\isacharparenright}{\kern0pt}\ {\isasymequiv}\ X{\isachardoublequoteclose}}%
\SNIP{end:8dea1c-0}{%
\setisabellecontext{Brake{\isacharunderscore}{\kern0pt}System}%
\isakeywordTWO{end}\isamarkupfalse%
}%
\SNIP{overloading:OclAsTypeBrakeDisk-0}{%
\setisabellecontext{Brake{\isacharunderscore}{\kern0pt}System}%
\isakeywordONE{overloading}\isamarkupfalse%
\ OclAsType\isactrlsub B\isactrlsub r\isactrlsub a\isactrlsub k\isactrlsub e\isactrlsub D\isactrlsub i\isactrlsub s\isactrlsub k\ {\isasymequiv}\ {\isachardoublequoteopen}OclAsType\isactrlsub B\isactrlsub r\isactrlsub a\isactrlsub k\isactrlsub e\isactrlsub D\isactrlsub i\isactrlsub s\isactrlsub k\ {\isacharcolon}{\kern0pt}{\isacharcolon}{\kern0pt}\isanewline}%
\SNIP{overloading:OclAsTypeBrakeDisk-1}{%
\ \ BrakeDisk\ {\isasymRightarrow}\ BrakeDisk{\isachardoublequoteclose}\isanewline}%
\SNIP{overloading:OclAsTypeBrakeDisk-2}{%
\isakeywordTWO{begin}}%
\SNIP{definition:OclAsTypeBrakeDisk-BrakeDisk-0}{%
\setisabellecontext{Brake{\isacharunderscore}{\kern0pt}System}%
\isakeywordONE{definition}\isamarkupfalse%
\ OclAsType\isactrlsub B\isactrlsub r\isactrlsub a\isactrlsub k\isactrlsub e\isactrlsub D\isactrlsub i\isactrlsub s\isactrlsub k{\isacharunderscore}{\kern0pt}BrakeDisk{\isacharbrackleft}{\kern0pt}code{\isacharunderscore}{\kern0pt}unfold{\isacharbrackright}{\kern0pt}{\isacharcolon}{\kern0pt}\isanewline}%
\SNIP{definition:OclAsTypeBrakeDisk-BrakeDisk-1}{%
\ \ \ \ {\isachardoublequoteopen}{\isacharparenleft}{\kern0pt}X{\isacharcolon}{\kern0pt}{\isacharcolon}{\kern0pt}BrakeDisk{\isacharparenright}{\kern0pt}\ {\isachardot}{\kern0pt}oclAsType{\isacharparenleft}{\kern0pt}BrakeDisk{\isacharparenright}{\kern0pt}\ {\isasymequiv}\ X{\isachardoublequoteclose}}%
\SNIP{end:8dea1c-0}{%
\setisabellecontext{Brake{\isacharunderscore}{\kern0pt}System}%
\isakeywordTWO{end}\isamarkupfalse%
}%
\SNIP{overloading:OclAsTypeBrakePad-0}{%
\setisabellecontext{Brake{\isacharunderscore}{\kern0pt}System}%
\isakeywordONE{overloading}\isamarkupfalse%
\ OclAsType\isactrlsub B\isactrlsub r\isactrlsub a\isactrlsub k\isactrlsub e\isactrlsub P\isactrlsub a\isactrlsub d\ {\isasymequiv}\ {\isachardoublequoteopen}OclAsType\isactrlsub B\isactrlsub r\isactrlsub a\isactrlsub k\isactrlsub e\isactrlsub P\isactrlsub a\isactrlsub d\ {\isacharcolon}{\kern0pt}{\isacharcolon}{\kern0pt}\isanewline}%
\SNIP{overloading:OclAsTypeBrakePad-1}{%
\ \ BrakePad\ {\isasymRightarrow}\ BrakePad{\isachardoublequoteclose}\isanewline}%
\SNIP{overloading:OclAsTypeBrakePad-2}{%
\isakeywordTWO{begin}}%
\SNIP{definition:OclAsTypeBrakePad-BrakePad-0}{%
\setisabellecontext{Brake{\isacharunderscore}{\kern0pt}System}%
\isakeywordONE{definition}\isamarkupfalse%
\ OclAsType\isactrlsub B\isactrlsub r\isactrlsub a\isactrlsub k\isactrlsub e\isactrlsub P\isactrlsub a\isactrlsub d{\isacharunderscore}{\kern0pt}BrakePad{\isacharbrackleft}{\kern0pt}code{\isacharunderscore}{\kern0pt}unfold{\isacharbrackright}{\kern0pt}{\isacharcolon}{\kern0pt}\isanewline}%
\SNIP{definition:OclAsTypeBrakePad-BrakePad-1}{%
\ \ \ \ {\isachardoublequoteopen}{\isacharparenleft}{\kern0pt}X{\isacharcolon}{\kern0pt}{\isacharcolon}{\kern0pt}BrakePad{\isacharparenright}{\kern0pt}\ {\isachardot}{\kern0pt}oclAsType{\isacharparenleft}{\kern0pt}BrakePad{\isacharparenright}{\kern0pt}\ {\isasymequiv}\ X{\isachardoublequoteclose}}%
\SNIP{end:8dea1c-0}{%
\setisabellecontext{Brake{\isacharunderscore}{\kern0pt}System}%
\isakeywordTWO{end}\isamarkupfalse%
}%
\SNIP{overloading:OclAsTypeCAD-Model-0}{%
\setisabellecontext{Brake{\isacharunderscore}{\kern0pt}System}%
\isakeywordONE{overloading}\isamarkupfalse%
\ OclAsType\isactrlsub C\isactrlsub A\isactrlsub D\isactrlsub {\isacharunderscore}{\kern0pt}\isactrlsub M\isactrlsub o\isactrlsub d\isactrlsub e\isactrlsub l\ {\isasymequiv}\ {\isachardoublequoteopen}OclAsType\isactrlsub C\isactrlsub A\isactrlsub D\isactrlsub {\isacharunderscore}{\kern0pt}\isactrlsub M\isactrlsub o\isactrlsub d\isactrlsub e\isactrlsub l\ {\isacharcolon}{\kern0pt}{\isacharcolon}{\kern0pt}\isanewline}%
\SNIP{overloading:OclAsTypeCAD-Model-1}{%
\ \ CAD{\isacharunderscore}{\kern0pt}Model\ {\isasymRightarrow}\ CAD{\isacharunderscore}{\kern0pt}Model{\isachardoublequoteclose}\isanewline}%
\SNIP{overloading:OclAsTypeCAD-Model-2}{%
\isakeywordTWO{begin}}%
\SNIP{definition:OclAsTypeCAD-Model-CAD-Model-0}{%
\setisabellecontext{Brake{\isacharunderscore}{\kern0pt}System}%
\isakeywordONE{definition}\isamarkupfalse%
\ OclAsType\isactrlsub C\isactrlsub A\isactrlsub D\isactrlsub {\isacharunderscore}{\kern0pt}\isactrlsub M\isactrlsub o\isactrlsub d\isactrlsub e\isactrlsub l{\isacharunderscore}{\kern0pt}CAD{\isacharunderscore}{\kern0pt}Model{\isacharbrackleft}{\kern0pt}code{\isacharunderscore}{\kern0pt}unfold{\isacharbrackright}{\kern0pt}{\isacharcolon}{\kern0pt}\isanewline}%
\SNIP{definition:OclAsTypeCAD-Model-CAD-Model-1}{%
\ \ \ \ {\isachardoublequoteopen}{\isacharparenleft}{\kern0pt}X{\isacharcolon}{\kern0pt}{\isacharcolon}{\kern0pt}CAD{\isacharunderscore}{\kern0pt}Model{\isacharparenright}{\kern0pt}\ {\isachardot}{\kern0pt}oclAsType{\isacharparenleft}{\kern0pt}CAD{\isacharunderscore}{\kern0pt}Model{\isacharparenright}{\kern0pt}\ {\isasymequiv}\ X{\isachardoublequoteclose}}%
\SNIP{end:8dea1c-0}{%
\setisabellecontext{Brake{\isacharunderscore}{\kern0pt}System}%
\isakeywordTWO{end}\isamarkupfalse%
}%
\SNIP{overloading:OclAsTypeNamespace-0}{%
\setisabellecontext{Brake{\isacharunderscore}{\kern0pt}System}%
\isakeywordONE{overloading}\isamarkupfalse%
\ OclAsType\isactrlsub N\isactrlsub a\isactrlsub m\isactrlsub e\isactrlsub s\isactrlsub p\isactrlsub a\isactrlsub c\isactrlsub e\ {\isasymequiv}\ {\isachardoublequoteopen}OclAsType\isactrlsub N\isactrlsub a\isactrlsub m\isactrlsub e\isactrlsub s\isactrlsub p\isactrlsub a\isactrlsub c\isactrlsub e\ {\isacharcolon}{\kern0pt}{\isacharcolon}{\kern0pt}\isanewline}%
\SNIP{overloading:OclAsTypeNamespace-1}{%
\ \ Namespace\ {\isasymRightarrow}\ Namespace{\isachardoublequoteclose}\isanewline}%
\SNIP{overloading:OclAsTypeNamespace-2}{%
\isakeywordTWO{begin}}%
\SNIP{definition:OclAsTypeNamespace-Namespace-0}{%
\setisabellecontext{Brake{\isacharunderscore}{\kern0pt}System}%
\isakeywordONE{definition}\isamarkupfalse%
\ OclAsType\isactrlsub N\isactrlsub a\isactrlsub m\isactrlsub e\isactrlsub s\isactrlsub p\isactrlsub a\isactrlsub c\isactrlsub e{\isacharunderscore}{\kern0pt}Namespace{\isacharbrackleft}{\kern0pt}code{\isacharunderscore}{\kern0pt}unfold{\isacharbrackright}{\kern0pt}{\isacharcolon}{\kern0pt}\isanewline}%
\SNIP{definition:OclAsTypeNamespace-Namespace-1}{%
\ \ \ \ {\isachardoublequoteopen}{\isacharparenleft}{\kern0pt}X{\isacharcolon}{\kern0pt}{\isacharcolon}{\kern0pt}Namespace{\isacharparenright}{\kern0pt}\ {\isachardot}{\kern0pt}oclAsType{\isacharparenleft}{\kern0pt}Namespace{\isacharparenright}{\kern0pt}\ {\isasymequiv}\ X{\isachardoublequoteclose}}%
\SNIP{end:8dea1c-0}{%
\setisabellecontext{Brake{\isacharunderscore}{\kern0pt}System}%
\isakeywordTWO{end}\isamarkupfalse%
}%
\SNIP{overloading:OclAsTypeParameter-0}{%
\setisabellecontext{Brake{\isacharunderscore}{\kern0pt}System}%
\isakeywordONE{overloading}\isamarkupfalse%
\ OclAsType\isactrlsub P\isactrlsub a\isactrlsub r\isactrlsub a\isactrlsub m\isactrlsub e\isactrlsub t\isactrlsub e\isactrlsub r\ {\isasymequiv}\ {\isachardoublequoteopen}OclAsType\isactrlsub P\isactrlsub a\isactrlsub r\isactrlsub a\isactrlsub m\isactrlsub e\isactrlsub t\isactrlsub e\isactrlsub r\ {\isacharcolon}{\kern0pt}{\isacharcolon}{\kern0pt}\isanewline}%
\SNIP{overloading:OclAsTypeParameter-1}{%
\ \ Parameter\ {\isasymRightarrow}\ Parameter{\isachardoublequoteclose}\isanewline}%
\SNIP{overloading:OclAsTypeParameter-2}{%
\isakeywordTWO{begin}}%
\SNIP{definition:OclAsTypeParameter-Parameter-0}{%
\setisabellecontext{Brake{\isacharunderscore}{\kern0pt}System}%
\isakeywordONE{definition}\isamarkupfalse%
\ OclAsType\isactrlsub P\isactrlsub a\isactrlsub r\isactrlsub a\isactrlsub m\isactrlsub e\isactrlsub t\isactrlsub e\isactrlsub r{\isacharunderscore}{\kern0pt}Parameter{\isacharbrackleft}{\kern0pt}code{\isacharunderscore}{\kern0pt}unfold{\isacharbrackright}{\kern0pt}{\isacharcolon}{\kern0pt}\isanewline}%
\SNIP{definition:OclAsTypeParameter-Parameter-1}{%
\ \ \ \ {\isachardoublequoteopen}{\isacharparenleft}{\kern0pt}X{\isacharcolon}{\kern0pt}{\isacharcolon}{\kern0pt}Parameter{\isacharparenright}{\kern0pt}\ {\isachardot}{\kern0pt}oclAsType{\isacharparenleft}{\kern0pt}Parameter{\isacharparenright}{\kern0pt}\ {\isasymequiv}\ X{\isachardoublequoteclose}}%
\SNIP{end:8dea1c-0}{%
\setisabellecontext{Brake{\isacharunderscore}{\kern0pt}System}%
\isakeywordTWO{end}\isamarkupfalse%
}%
\SNIP{overloading:OclAsTypeNumericParameter-0}{%
\setisabellecontext{Brake{\isacharunderscore}{\kern0pt}System}%
\isakeywordONE{overloading}\isamarkupfalse%
\ OclAsType\isactrlsub N\isactrlsub u\isactrlsub m\isactrlsub e\isactrlsub r\isactrlsub i\isactrlsub c\isactrlsub P\isactrlsub a\isactrlsub r\isactrlsub a\isactrlsub m\isactrlsub e\isactrlsub t\isactrlsub e\isactrlsub r\ {\isasymequiv}\isanewline}%
\SNIP{overloading:OclAsTypeNumericParameter-1}{%
\ \ {\isachardoublequoteopen}OclAsType\isactrlsub N\isactrlsub u\isactrlsub m\isactrlsub e\isactrlsub r\isactrlsub i\isactrlsub c\isactrlsub P\isactrlsub a\isactrlsub r\isactrlsub a\isactrlsub m\isactrlsub e\isactrlsub t\isactrlsub e\isactrlsub r\ {\isacharcolon}{\kern0pt}{\isacharcolon}{\kern0pt}\ NumericParameter\ {\isasymRightarrow}\ NumericParameter{\isachardoublequoteclose}\isanewline}%
\SNIP{overloading:OclAsTypeNumericParameter-2}{%
\isakeywordTWO{begin}}%
\SNIP{definition:OclAsTypeNumericParameter-NumericParameter-0}{%
\setisabellecontext{Brake{\isacharunderscore}{\kern0pt}System}%
\isakeywordONE{definition}\isamarkupfalse%
\ OclAsType\isactrlsub N\isactrlsub u\isactrlsub m\isactrlsub e\isactrlsub r\isactrlsub i\isactrlsub c\isactrlsub P\isactrlsub a\isactrlsub r\isactrlsub a\isactrlsub m\isactrlsub e\isactrlsub t\isactrlsub e\isactrlsub r{\isacharunderscore}{\kern0pt}NumericParameter{\isacharbrackleft}{\kern0pt}code{\isacharunderscore}{\kern0pt}unfold{\isacharbrackright}{\kern0pt}{\isacharcolon}{\kern0pt}\isanewline}%
\SNIP{definition:OclAsTypeNumericParameter-NumericParameter-1}{%
\ \ \ \ {\isachardoublequoteopen}{\isacharparenleft}{\kern0pt}X{\isacharcolon}{\kern0pt}{\isacharcolon}{\kern0pt}NumericParameter{\isacharparenright}{\kern0pt}\ {\isachardot}{\kern0pt}oclAsType{\isacharparenleft}{\kern0pt}NumericParameter{\isacharparenright}{\kern0pt}\ {\isasymequiv}\ X{\isachardoublequoteclose}}%
\SNIP{end:8dea1c-0}{%
\setisabellecontext{Brake{\isacharunderscore}{\kern0pt}System}%
\isakeywordTWO{end}\isamarkupfalse%
}%
\SNIP{overloading:OclAsTypeStringParameter-0}{%
\setisabellecontext{Brake{\isacharunderscore}{\kern0pt}System}%
\isakeywordONE{overloading}\isamarkupfalse%
\ OclAsType\isactrlsub S\isactrlsub t\isactrlsub r\isactrlsub i\isactrlsub n\isactrlsub g\isactrlsub P\isactrlsub a\isactrlsub r\isactrlsub a\isactrlsub m\isactrlsub e\isactrlsub t\isactrlsub e\isactrlsub r\ {\isasymequiv}\ {\isachardoublequoteopen}OclAsType\isactrlsub S\isactrlsub t\isactrlsub r\isactrlsub i\isactrlsub n\isactrlsub g\isactrlsub P\isactrlsub a\isactrlsub r\isactrlsub a\isactrlsub m\isactrlsub e\isactrlsub t\isactrlsub e\isactrlsub r\ {\isacharcolon}{\kern0pt}{\isacharcolon}{\kern0pt}\isanewline}%
\SNIP{overloading:OclAsTypeStringParameter-1}{%
\ \ \ \ \ \ \ \ \ \ \ \ \ \ \ \ \ \ \ \ \ \ \ \ \ \ \ \ \ \ \ \ \ \ \ \ \ \ \ \ StringParameter\ {\isasymRightarrow}\ StringParameter{\isachardoublequoteclose}\isanewline}%
\SNIP{overloading:OclAsTypeStringParameter-2}{%
\isakeywordTWO{begin}}%
\SNIP{definition:OclAsTypeStringParameter-StringParameter-0}{%
\setisabellecontext{Brake{\isacharunderscore}{\kern0pt}System}%
\isakeywordONE{definition}\isamarkupfalse%
\ OclAsType\isactrlsub S\isactrlsub t\isactrlsub r\isactrlsub i\isactrlsub n\isactrlsub g\isactrlsub P\isactrlsub a\isactrlsub r\isactrlsub a\isactrlsub m\isactrlsub e\isactrlsub t\isactrlsub e\isactrlsub r{\isacharunderscore}{\kern0pt}StringParameter{\isacharbrackleft}{\kern0pt}code{\isacharunderscore}{\kern0pt}unfold{\isacharbrackright}{\kern0pt}{\isacharcolon}{\kern0pt}\isanewline}%
\SNIP{definition:OclAsTypeStringParameter-StringParameter-1}{%
\ \ \ \ {\isachardoublequoteopen}{\isacharparenleft}{\kern0pt}X{\isacharcolon}{\kern0pt}{\isacharcolon}{\kern0pt}StringParameter{\isacharparenright}{\kern0pt}\ {\isachardot}{\kern0pt}oclAsType{\isacharparenleft}{\kern0pt}StringParameter{\isacharparenright}{\kern0pt}\ {\isasymequiv}\ X{\isachardoublequoteclose}}%
\SNIP{end:8dea1c-0}{%
\setisabellecontext{Brake{\isacharunderscore}{\kern0pt}System}%
\isakeywordTWO{end}\isamarkupfalse%
}%
\SNIP{overloading:OclAsTypeBooleanParameter-0}{%
\setisabellecontext{Brake{\isacharunderscore}{\kern0pt}System}%
\isakeywordONE{overloading}\isamarkupfalse%
\ OclAsType\isactrlsub B\isactrlsub o\isactrlsub o\isactrlsub l\isactrlsub e\isactrlsub a\isactrlsub n\isactrlsub P\isactrlsub a\isactrlsub r\isactrlsub a\isactrlsub m\isactrlsub e\isactrlsub t\isactrlsub e\isactrlsub r\ {\isasymequiv}\isanewline}%
\SNIP{overloading:OclAsTypeBooleanParameter-1}{%
\ \ {\isachardoublequoteopen}OclAsType\isactrlsub B\isactrlsub o\isactrlsub o\isactrlsub l\isactrlsub e\isactrlsub a\isactrlsub n\isactrlsub P\isactrlsub a\isactrlsub r\isactrlsub a\isactrlsub m\isactrlsub e\isactrlsub t\isactrlsub e\isactrlsub r\ {\isacharcolon}{\kern0pt}{\isacharcolon}{\kern0pt}\ BooleanParameter\ {\isasymRightarrow}\ BooleanParameter{\isachardoublequoteclose}\isanewline}%
\SNIP{overloading:OclAsTypeBooleanParameter-2}{%
\isakeywordTWO{begin}}%
\SNIP{definition:OclAsTypeBooleanParameter-BooleanParameter-0}{%
\setisabellecontext{Brake{\isacharunderscore}{\kern0pt}System}%
\isakeywordONE{definition}\isamarkupfalse%
\ OclAsType\isactrlsub B\isactrlsub o\isactrlsub o\isactrlsub l\isactrlsub e\isactrlsub a\isactrlsub n\isactrlsub P\isactrlsub a\isactrlsub r\isactrlsub a\isactrlsub m\isactrlsub e\isactrlsub t\isactrlsub e\isactrlsub r{\isacharunderscore}{\kern0pt}BooleanParameter{\isacharbrackleft}{\kern0pt}code{\isacharunderscore}{\kern0pt}unfold{\isacharbrackright}{\kern0pt}{\isacharcolon}{\kern0pt}\isanewline}%
\SNIP{definition:OclAsTypeBooleanParameter-BooleanParameter-1}{%
\ \ \ \ {\isachardoublequoteopen}{\isacharparenleft}{\kern0pt}X{\isacharcolon}{\kern0pt}{\isacharcolon}{\kern0pt}BooleanParameter{\isacharparenright}{\kern0pt}\ {\isachardot}{\kern0pt}oclAsType{\isacharparenleft}{\kern0pt}BooleanParameter{\isacharparenright}{\kern0pt}\ {\isasymequiv}\ X{\isachardoublequoteclose}}%
\SNIP{end:8dea1c-0}{%
\setisabellecontext{Brake{\isacharunderscore}{\kern0pt}System}%
\isakeywordTWO{end}\isamarkupfalse%
}%
\SNIP{overloading:OclAsTypeBrakeComponent-0}{%
\setisabellecontext{Brake{\isacharunderscore}{\kern0pt}System}%
\isakeywordONE{overloading}\isamarkupfalse%
\ OclAsType\isactrlsub B\isactrlsub r\isactrlsub a\isactrlsub k\isactrlsub e\isactrlsub C\isactrlsub o\isactrlsub m\isactrlsub p\isactrlsub o\isactrlsub n\isactrlsub e\isactrlsub n\isactrlsub t\ {\isasymequiv}\isanewline}%
\SNIP{overloading:OclAsTypeBrakeComponent-1}{%
\ \ {\isachardoublequoteopen}OclAsType\isactrlsub B\isactrlsub r\isactrlsub a\isactrlsub k\isactrlsub e\isactrlsub C\isactrlsub o\isactrlsub m\isactrlsub p\isactrlsub o\isactrlsub n\isactrlsub e\isactrlsub n\isactrlsub t\ {\isacharcolon}{\kern0pt}{\isacharcolon}{\kern0pt}\ ABSSensor\ {\isasymRightarrow}\ BrakeComponent{\isachardoublequoteclose}\isanewline}%
\SNIP{overloading:OclAsTypeBrakeComponent-2}{%
\isakeywordTWO{begin}}%
\SNIP{definition:OclAsTypeBrakeComponent-ABSSensor-0}{%
\setisabellecontext{Brake{\isacharunderscore}{\kern0pt}System}%
\isakeywordONE{definition}\isamarkupfalse%
\ OclAsType\isactrlsub B\isactrlsub r\isactrlsub a\isactrlsub k\isactrlsub e\isactrlsub C\isactrlsub o\isactrlsub m\isactrlsub p\isactrlsub o\isactrlsub n\isactrlsub e\isactrlsub n\isactrlsub t{\isacharunderscore}{\kern0pt}ABSSensor{\isacharcolon}{\kern0pt}\isanewline}%
\SNIP{definition:OclAsTypeBrakeComponent-ABSSensor-1}{%
\ \ \ \ \ \ {\isachardoublequoteopen}{\isacharparenleft}{\kern0pt}X{\isacharcolon}{\kern0pt}{\isacharcolon}{\kern0pt}ABSSensor{\isacharparenright}{\kern0pt}\ {\isachardot}{\kern0pt}oclAsType{\isacharparenleft}{\kern0pt}BrakeComponent{\isacharparenright}{\kern0pt}\ {\isasymequiv}\isanewline}%
\SNIP{definition:OclAsTypeBrakeComponent-ABSSensor-2}{%
\ \ \ \ \ \ \ \ \ \ \ \ \ \ \ \ {\isacharparenleft}{\kern0pt}{\isasymlambda}{\isasymtau}\ {\isachardot}{\kern0pt}\ case\ X\ {\isasymtau}\ of\isanewline}%
\SNIP{definition:OclAsTypeBrakeComponent-ABSSensor-3}{%
\ \ \ \ \ \ \ \ \ \ \ \ \ \ \ \ \ \ \ \ \ \ \ \ \ \ {\isasymbottom}\ {\isasymRightarrow}\ invalid\ {\isasymtau}\isanewline}%
\SNIP{definition:OclAsTypeBrakeComponent-ABSSensor-4}{%
\ \ \ \ \ \ \ \ \ \ \ \ \ \ \ \ \ \ \ \ \ \ \ {\isacharbar}{\kern0pt}\ {\isasymlfloor}{\isasymbottom}{\isasymrfloor}\ {\isasymRightarrow}\ null\ {\isasymtau}\isanewline}%
\SNIP{definition:OclAsTypeBrakeComponent-ABSSensor-5}{%
\ \ \ \ \ \ \ \ \ \ \ \ \ \ \ \ \ \ \ \ \ \ \ {\isacharbar}{\kern0pt}\ {\isasymlfloor}{\isasymlfloor}mk\isactrlsub A\isactrlsub B\isactrlsub S\isactrlsub S\isactrlsub e\isactrlsub n\isactrlsub s\isactrlsub o\isactrlsub r\ oid\ a\ b\ c\ d\ {\isacharunderscore}{\kern0pt}\ {\isacharunderscore}{\kern0pt}\ {\isacharunderscore}{\kern0pt}\ {\isacharunderscore}{\kern0pt}{\isasymrfloor}{\isasymrfloor}\ {\isasymRightarrow}\isanewline}%
\SNIP{definition:OclAsTypeBrakeComponent-ABSSensor-6}{%
\ \ \ \ \ \ \ \ \ \ \ \ \ \ \ \ \ \ \ \ \ \ \ \ \ \ \ \ {\isasymlfloor}{\isasymlfloor}mk\isactrlsub B\isactrlsub r\isactrlsub a\isactrlsub k\isactrlsub e\isactrlsub C\isactrlsub o\isactrlsub m\isactrlsub p\isactrlsub o\isactrlsub n\isactrlsub e\isactrlsub n\isactrlsub t\ oid\ a\ b\ c\ d{\isasymrfloor}{\isasymrfloor}{\isacharparenright}{\kern0pt}{\isachardoublequoteclose}}%
\SNIP{end:8dea1c-0}{%
\setisabellecontext{Brake{\isacharunderscore}{\kern0pt}System}%
\isakeywordTWO{end}\isamarkupfalse%
}%
\SNIP{overloading:OclAsTypeBrakeComponent-0}{%
\setisabellecontext{Brake{\isacharunderscore}{\kern0pt}System}%
\isakeywordONE{overloading}\isamarkupfalse%
\ OclAsType\isactrlsub B\isactrlsub r\isactrlsub a\isactrlsub k\isactrlsub e\isactrlsub C\isactrlsub o\isactrlsub m\isactrlsub p\isactrlsub o\isactrlsub n\isactrlsub e\isactrlsub n\isactrlsub t\ {\isasymequiv}\isanewline}%
\SNIP{overloading:OclAsTypeBrakeComponent-1}{%
\ \ {\isachardoublequoteopen}OclAsType\isactrlsub B\isactrlsub r\isactrlsub a\isactrlsub k\isactrlsub e\isactrlsub C\isactrlsub o\isactrlsub m\isactrlsub p\isactrlsub o\isactrlsub n\isactrlsub e\isactrlsub n\isactrlsub t\ {\isacharcolon}{\kern0pt}{\isacharcolon}{\kern0pt}\ BrakeHose\ {\isasymRightarrow}\ BrakeComponent{\isachardoublequoteclose}\isanewline}%
\SNIP{overloading:OclAsTypeBrakeComponent-2}{%
\isakeywordTWO{begin}}%
\SNIP{definition:OclAsTypeBrakeComponent-BrakeHose-0}{%
\setisabellecontext{Brake{\isacharunderscore}{\kern0pt}System}%
\isakeywordONE{definition}\isamarkupfalse%
\ OclAsType\isactrlsub B\isactrlsub r\isactrlsub a\isactrlsub k\isactrlsub e\isactrlsub C\isactrlsub o\isactrlsub m\isactrlsub p\isactrlsub o\isactrlsub n\isactrlsub e\isactrlsub n\isactrlsub t{\isacharunderscore}{\kern0pt}BrakeHose{\isacharcolon}{\kern0pt}\isanewline}%
\SNIP{definition:OclAsTypeBrakeComponent-BrakeHose-1}{%
\ \ \ \ \ \ {\isachardoublequoteopen}{\isacharparenleft}{\kern0pt}X{\isacharcolon}{\kern0pt}{\isacharcolon}{\kern0pt}BrakeHose{\isacharparenright}{\kern0pt}\ {\isachardot}{\kern0pt}oclAsType{\isacharparenleft}{\kern0pt}BrakeComponent{\isacharparenright}{\kern0pt}\ {\isasymequiv}\isanewline}%
\SNIP{definition:OclAsTypeBrakeComponent-BrakeHose-2}{%
\ \ \ \ \ \ \ \ \ \ \ \ \ \ \ \ {\isacharparenleft}{\kern0pt}{\isasymlambda}{\isasymtau}\ {\isachardot}{\kern0pt}\ case\ X\ {\isasymtau}\ of\isanewline}%
\SNIP{definition:OclAsTypeBrakeComponent-BrakeHose-3}{%
\ \ \ \ \ \ \ \ \ \ \ \ \ \ \ \ \ \ \ \ \ \ \ \ \ \ {\isasymbottom}\ {\isasymRightarrow}\ invalid\ {\isasymtau}\isanewline}%
\SNIP{definition:OclAsTypeBrakeComponent-BrakeHose-4}{%
\ \ \ \ \ \ \ \ \ \ \ \ \ \ \ \ \ \ \ \ \ \ \ {\isacharbar}{\kern0pt}\ {\isasymlfloor}{\isasymbottom}{\isasymrfloor}\ {\isasymRightarrow}\ null\ {\isasymtau}\isanewline}%
\SNIP{definition:OclAsTypeBrakeComponent-BrakeHose-5}{%
\ \ \ \ \ \ \ \ \ \ \ \ \ \ \ \ \ \ \ \ \ \ \ {\isacharbar}{\kern0pt}\ {\isasymlfloor}{\isasymlfloor}mk\isactrlsub B\isactrlsub r\isactrlsub a\isactrlsub k\isactrlsub e\isactrlsub H\isactrlsub o\isactrlsub s\isactrlsub e\ oid\ a\ b\ c\ d\ {\isacharunderscore}{\kern0pt}\ {\isacharunderscore}{\kern0pt}\ {\isacharunderscore}{\kern0pt}{\isasymrfloor}{\isasymrfloor}\ {\isasymRightarrow}\isanewline}%
\SNIP{definition:OclAsTypeBrakeComponent-BrakeHose-6}{%
\ \ \ \ \ \ \ \ \ \ \ \ \ \ \ \ \ \ \ \ \ \ \ \ \ \ \ \ {\isasymlfloor}{\isasymlfloor}mk\isactrlsub B\isactrlsub r\isactrlsub a\isactrlsub k\isactrlsub e\isactrlsub C\isactrlsub o\isactrlsub m\isactrlsub p\isactrlsub o\isactrlsub n\isactrlsub e\isactrlsub n\isactrlsub t\ oid\ a\ b\ c\ d{\isasymrfloor}{\isasymrfloor}{\isacharparenright}{\kern0pt}{\isachardoublequoteclose}}%
\SNIP{end:8dea1c-0}{%
\setisabellecontext{Brake{\isacharunderscore}{\kern0pt}System}%
\isakeywordTWO{end}\isamarkupfalse%
}%
\SNIP{overloading:OclAsTypeBrakeComponent-0}{%
\setisabellecontext{Brake{\isacharunderscore}{\kern0pt}System}%
\isakeywordONE{overloading}\isamarkupfalse%
\ OclAsType\isactrlsub B\isactrlsub r\isactrlsub a\isactrlsub k\isactrlsub e\isactrlsub C\isactrlsub o\isactrlsub m\isactrlsub p\isactrlsub o\isactrlsub n\isactrlsub e\isactrlsub n\isactrlsub t\ {\isasymequiv}\isanewline}%
\SNIP{overloading:OclAsTypeBrakeComponent-1}{%
\ \ {\isachardoublequoteopen}OclAsType\isactrlsub B\isactrlsub r\isactrlsub a\isactrlsub k\isactrlsub e\isactrlsub C\isactrlsub o\isactrlsub m\isactrlsub p\isactrlsub o\isactrlsub n\isactrlsub e\isactrlsub n\isactrlsub t\ {\isacharcolon}{\kern0pt}{\isacharcolon}{\kern0pt}\ BrakeDisk\ {\isasymRightarrow}\ BrakeComponent{\isachardoublequoteclose}\isanewline}%
\SNIP{overloading:OclAsTypeBrakeComponent-2}{%
\isakeywordTWO{begin}}%
\SNIP{definition:OclAsTypeBrakeComponent-BrakeDisk-0}{%
\setisabellecontext{Brake{\isacharunderscore}{\kern0pt}System}%
\isakeywordONE{definition}\isamarkupfalse%
\ OclAsType\isactrlsub B\isactrlsub r\isactrlsub a\isactrlsub k\isactrlsub e\isactrlsub C\isactrlsub o\isactrlsub m\isactrlsub p\isactrlsub o\isactrlsub n\isactrlsub e\isactrlsub n\isactrlsub t{\isacharunderscore}{\kern0pt}BrakeDisk{\isacharcolon}{\kern0pt}\isanewline}%
\SNIP{definition:OclAsTypeBrakeComponent-BrakeDisk-1}{%
\ \ \ \ \ \ {\isachardoublequoteopen}{\isacharparenleft}{\kern0pt}X{\isacharcolon}{\kern0pt}{\isacharcolon}{\kern0pt}BrakeDisk{\isacharparenright}{\kern0pt}\ {\isachardot}{\kern0pt}oclAsType{\isacharparenleft}{\kern0pt}BrakeComponent{\isacharparenright}{\kern0pt}\ {\isasymequiv}\isanewline}%
\SNIP{definition:OclAsTypeBrakeComponent-BrakeDisk-2}{%
\ \ \ \ \ \ \ \ \ \ \ \ \ \ \ \ {\isacharparenleft}{\kern0pt}{\isasymlambda}{\isasymtau}\ {\isachardot}{\kern0pt}\ case\ X\ {\isasymtau}\ of\isanewline}%
\SNIP{definition:OclAsTypeBrakeComponent-BrakeDisk-3}{%
\ \ \ \ \ \ \ \ \ \ \ \ \ \ \ \ \ \ \ \ \ \ \ \ \ \ {\isasymbottom}\ {\isasymRightarrow}\ invalid\ {\isasymtau}\isanewline}%
\SNIP{definition:OclAsTypeBrakeComponent-BrakeDisk-4}{%
\ \ \ \ \ \ \ \ \ \ \ \ \ \ \ \ \ \ \ \ \ \ \ {\isacharbar}{\kern0pt}\ {\isasymlfloor}{\isasymbottom}{\isasymrfloor}\ {\isasymRightarrow}\ null\ {\isasymtau}\isanewline}%
\SNIP{definition:OclAsTypeBrakeComponent-BrakeDisk-5}{%
\ \ \ \ \ \ \ \ \ \ \ \ \ \ \ \ \ \ \ \ \ \ \ {\isacharbar}{\kern0pt}\ {\isasymlfloor}{\isasymlfloor}mk\isactrlsub B\isactrlsub r\isactrlsub a\isactrlsub k\isactrlsub e\isactrlsub D\isactrlsub i\isactrlsub s\isactrlsub k\ oid\ a\ b\ c\ d\ {\isacharunderscore}{\kern0pt}\ {\isacharunderscore}{\kern0pt}\ {\isacharunderscore}{\kern0pt}\ {\isacharunderscore}{\kern0pt}\ {\isacharunderscore}{\kern0pt}\ {\isacharunderscore}{\kern0pt}\ {\isacharunderscore}{\kern0pt}\ {\isacharunderscore}{\kern0pt}{\isasymrfloor}{\isasymrfloor}\ {\isasymRightarrow}\isanewline}%
\SNIP{definition:OclAsTypeBrakeComponent-BrakeDisk-6}{%
\ \ \ \ \ \ \ \ \ \ \ \ \ \ \ \ \ \ \ \ \ \ \ \ \ \ \ \ {\isasymlfloor}{\isasymlfloor}mk\isactrlsub B\isactrlsub r\isactrlsub a\isactrlsub k\isactrlsub e\isactrlsub C\isactrlsub o\isactrlsub m\isactrlsub p\isactrlsub o\isactrlsub n\isactrlsub e\isactrlsub n\isactrlsub t\ oid\ a\ b\ c\ d{\isasymrfloor}{\isasymrfloor}{\isacharparenright}{\kern0pt}{\isachardoublequoteclose}}%
\SNIP{end:8dea1c-0}{%
\setisabellecontext{Brake{\isacharunderscore}{\kern0pt}System}%
\isakeywordTWO{end}\isamarkupfalse%
}%
\SNIP{overloading:OclAsTypeBrakeComponent-0}{%
\setisabellecontext{Brake{\isacharunderscore}{\kern0pt}System}%
\isakeywordONE{overloading}\isamarkupfalse%
\ OclAsType\isactrlsub B\isactrlsub r\isactrlsub a\isactrlsub k\isactrlsub e\isactrlsub C\isactrlsub o\isactrlsub m\isactrlsub p\isactrlsub o\isactrlsub n\isactrlsub e\isactrlsub n\isactrlsub t\ {\isasymequiv}\isanewline}%
\SNIP{overloading:OclAsTypeBrakeComponent-1}{%
\ \ {\isachardoublequoteopen}OclAsType\isactrlsub B\isactrlsub r\isactrlsub a\isactrlsub k\isactrlsub e\isactrlsub C\isactrlsub o\isactrlsub m\isactrlsub p\isactrlsub o\isactrlsub n\isactrlsub e\isactrlsub n\isactrlsub t\ {\isacharcolon}{\kern0pt}{\isacharcolon}{\kern0pt}\ BrakePad\ {\isasymRightarrow}\ BrakeComponent{\isachardoublequoteclose}\isanewline}%
\SNIP{overloading:OclAsTypeBrakeComponent-2}{%
\isakeywordTWO{begin}}%
\SNIP{definition:OclAsTypeBrakeComponent-BrakePad-0}{%
\setisabellecontext{Brake{\isacharunderscore}{\kern0pt}System}%
\isakeywordONE{definition}\isamarkupfalse%
\ OclAsType\isactrlsub B\isactrlsub r\isactrlsub a\isactrlsub k\isactrlsub e\isactrlsub C\isactrlsub o\isactrlsub m\isactrlsub p\isactrlsub o\isactrlsub n\isactrlsub e\isactrlsub n\isactrlsub t{\isacharunderscore}{\kern0pt}BrakePad{\isacharcolon}{\kern0pt}\isanewline}%
\SNIP{definition:OclAsTypeBrakeComponent-BrakePad-1}{%
\ \ \ \ \ \ {\isachardoublequoteopen}{\isacharparenleft}{\kern0pt}X{\isacharcolon}{\kern0pt}{\isacharcolon}{\kern0pt}BrakePad{\isacharparenright}{\kern0pt}\ {\isachardot}{\kern0pt}oclAsType{\isacharparenleft}{\kern0pt}BrakeComponent{\isacharparenright}{\kern0pt}\ {\isasymequiv}\isanewline}%
\SNIP{definition:OclAsTypeBrakeComponent-BrakePad-2}{%
\ \ \ \ \ \ \ \ \ \ \ \ \ \ \ \ {\isacharparenleft}{\kern0pt}{\isasymlambda}{\isasymtau}\ {\isachardot}{\kern0pt}\ case\ X\ {\isasymtau}\ of\isanewline}%
\SNIP{definition:OclAsTypeBrakeComponent-BrakePad-3}{%
\ \ \ \ \ \ \ \ \ \ \ \ \ \ \ \ \ \ \ \ \ \ \ \ \ \ {\isasymbottom}\ {\isasymRightarrow}\ invalid\ {\isasymtau}\isanewline}%
\SNIP{definition:OclAsTypeBrakeComponent-BrakePad-4}{%
\ \ \ \ \ \ \ \ \ \ \ \ \ \ \ \ \ \ \ \ \ \ \ {\isacharbar}{\kern0pt}\ {\isasymlfloor}{\isasymbottom}{\isasymrfloor}\ {\isasymRightarrow}\ null\ {\isasymtau}\isanewline}%
\SNIP{definition:OclAsTypeBrakeComponent-BrakePad-5}{%
\ \ \ \ \ \ \ \ \ \ \ \ \ \ \ \ \ \ \ \ \ \ \ {\isacharbar}{\kern0pt}\ {\isasymlfloor}{\isasymlfloor}mk\isactrlsub B\isactrlsub r\isactrlsub a\isactrlsub k\isactrlsub e\isactrlsub P\isactrlsub a\isactrlsub d\ oid\ a\ b\ c\ d\ {\isacharunderscore}{\kern0pt}\ {\isacharunderscore}{\kern0pt}\ {\isacharunderscore}{\kern0pt}\ {\isacharunderscore}{\kern0pt}{\isasymrfloor}{\isasymrfloor}\ {\isasymRightarrow}\isanewline}%
\SNIP{definition:OclAsTypeBrakeComponent-BrakePad-6}{%
\ \ \ \ \ \ \ \ \ \ \ \ \ \ \ \ \ \ \ \ \ \ \ \ \ \ \ \ {\isasymlfloor}{\isasymlfloor}mk\isactrlsub B\isactrlsub r\isactrlsub a\isactrlsub k\isactrlsub e\isactrlsub C\isactrlsub o\isactrlsub m\isactrlsub p\isactrlsub o\isactrlsub n\isactrlsub e\isactrlsub n\isactrlsub t\ oid\ a\ b\ c\ d{\isasymrfloor}{\isasymrfloor}{\isacharparenright}{\kern0pt}{\isachardoublequoteclose}}%
\SNIP{end:8dea1c-0}{%
\setisabellecontext{Brake{\isacharunderscore}{\kern0pt}System}%
\isakeywordTWO{end}\isamarkupfalse%
}%
\SNIP{overloading:OclAsTypeBrakeComponent-0}{%
\setisabellecontext{Brake{\isacharunderscore}{\kern0pt}System}%
\isakeywordONE{overloading}\isamarkupfalse%
\ OclAsType\isactrlsub B\isactrlsub r\isactrlsub a\isactrlsub k\isactrlsub e\isactrlsub C\isactrlsub o\isactrlsub m\isactrlsub p\isactrlsub o\isactrlsub n\isactrlsub e\isactrlsub n\isactrlsub t\ {\isasymequiv}\isanewline}%
\SNIP{overloading:OclAsTypeBrakeComponent-1}{%
\ \ {\isachardoublequoteopen}OclAsType\isactrlsub B\isactrlsub r\isactrlsub a\isactrlsub k\isactrlsub e\isactrlsub C\isactrlsub o\isactrlsub m\isactrlsub p\isactrlsub o\isactrlsub n\isactrlsub e\isactrlsub n\isactrlsub t\ {\isacharcolon}{\kern0pt}{\isacharcolon}{\kern0pt}\ BrakeCaliper\ {\isasymRightarrow}\ BrakeComponent{\isachardoublequoteclose}\isanewline}%
\SNIP{overloading:OclAsTypeBrakeComponent-2}{%
\isakeywordTWO{begin}}%
\SNIP{definition:OclAsTypeBrakeComponent-BrakeCaliper-0}{%
\setisabellecontext{Brake{\isacharunderscore}{\kern0pt}System}%
\isakeywordONE{definition}\isamarkupfalse%
\ OclAsType\isactrlsub B\isactrlsub r\isactrlsub a\isactrlsub k\isactrlsub e\isactrlsub C\isactrlsub o\isactrlsub m\isactrlsub p\isactrlsub o\isactrlsub n\isactrlsub e\isactrlsub n\isactrlsub t{\isacharunderscore}{\kern0pt}BrakeCaliper{\isacharcolon}{\kern0pt}\isanewline}%
\SNIP{definition:OclAsTypeBrakeComponent-BrakeCaliper-1}{%
\ \ \ \ \ \ {\isachardoublequoteopen}{\isacharparenleft}{\kern0pt}X{\isacharcolon}{\kern0pt}{\isacharcolon}{\kern0pt}BrakeCaliper{\isacharparenright}{\kern0pt}\ {\isachardot}{\kern0pt}oclAsType{\isacharparenleft}{\kern0pt}BrakeComponent{\isacharparenright}{\kern0pt}\ {\isasymequiv}\isanewline}%
\SNIP{definition:OclAsTypeBrakeComponent-BrakeCaliper-2}{%
\ \ \ \ \ \ \ \ \ \ \ \ \ \ \ \ {\isacharparenleft}{\kern0pt}{\isasymlambda}{\isasymtau}\ {\isachardot}{\kern0pt}\ case\ X\ {\isasymtau}\ of\isanewline}%
\SNIP{definition:OclAsTypeBrakeComponent-BrakeCaliper-3}{%
\ \ \ \ \ \ \ \ \ \ \ \ \ \ \ \ \ \ \ \ \ \ \ \ \ \ {\isasymbottom}\ {\isasymRightarrow}\ invalid\ {\isasymtau}\isanewline}%
\SNIP{definition:OclAsTypeBrakeComponent-BrakeCaliper-4}{%
\ \ \ \ \ \ \ \ \ \ \ \ \ \ \ \ \ \ \ \ \ \ \ {\isacharbar}{\kern0pt}\ {\isasymlfloor}{\isasymbottom}{\isasymrfloor}\ {\isasymRightarrow}\ null\ {\isasymtau}\isanewline}%
\SNIP{definition:OclAsTypeBrakeComponent-BrakeCaliper-5}{%
\ \ \ \ \ \ \ \ \ \ \ \ \ \ \ \ \ \ \ \ \ \ \ {\isacharbar}{\kern0pt}\ {\isasymlfloor}{\isasymlfloor}mk\isactrlsub B\isactrlsub r\isactrlsub a\isactrlsub k\isactrlsub e\isactrlsub C\isactrlsub a\isactrlsub l\isactrlsub i\isactrlsub p\isactrlsub e\isactrlsub r\ oid\ a\ b\ c\ d\ {\isacharunderscore}{\kern0pt}\ {\isacharunderscore}{\kern0pt}{\isasymrfloor}{\isasymrfloor}\ {\isasymRightarrow}\isanewline}%
\SNIP{definition:OclAsTypeBrakeComponent-BrakeCaliper-6}{%
\ \ \ \ \ \ \ \ \ \ \ \ \ \ \ \ \ \ \ \ \ \ \ \ \ \ \ \ {\isasymlfloor}{\isasymlfloor}mk\isactrlsub B\isactrlsub r\isactrlsub a\isactrlsub k\isactrlsub e\isactrlsub C\isactrlsub o\isactrlsub m\isactrlsub p\isactrlsub o\isactrlsub n\isactrlsub e\isactrlsub n\isactrlsub t\ oid\ a\ b\ c\ d{\isasymrfloor}{\isasymrfloor}{\isacharparenright}{\kern0pt}{\isachardoublequoteclose}}%
\SNIP{end:8dea1c-0}{%
\setisabellecontext{Brake{\isacharunderscore}{\kern0pt}System}%
\isakeywordTWO{end}\isamarkupfalse%
}%
\SNIP{overloading:OclAsTypeParameter-0}{%
\setisabellecontext{Brake{\isacharunderscore}{\kern0pt}System}%
\isakeywordONE{overloading}\isamarkupfalse%
\ OclAsType\isactrlsub P\isactrlsub a\isactrlsub r\isactrlsub a\isactrlsub m\isactrlsub e\isactrlsub t\isactrlsub e\isactrlsub r\ {\isasymequiv}\isanewline}%
\SNIP{overloading:OclAsTypeParameter-1}{%
\ \ {\isachardoublequoteopen}OclAsType\isactrlsub P\isactrlsub a\isactrlsub r\isactrlsub a\isactrlsub m\isactrlsub e\isactrlsub t\isactrlsub e\isactrlsub r\ {\isacharcolon}{\kern0pt}{\isacharcolon}{\kern0pt}\ NumericParameter\ {\isasymRightarrow}\ Parameter{\isachardoublequoteclose}\isanewline}%
\SNIP{overloading:OclAsTypeParameter-2}{%
\isakeywordTWO{begin}}%
\SNIP{definition:OclAsTypeParameter-NumericParameter-0}{%
\setisabellecontext{Brake{\isacharunderscore}{\kern0pt}System}%
\isakeywordONE{definition}\isamarkupfalse%
\ OclAsType\isactrlsub P\isactrlsub a\isactrlsub r\isactrlsub a\isactrlsub m\isactrlsub e\isactrlsub t\isactrlsub e\isactrlsub r{\isacharunderscore}{\kern0pt}NumericParameter{\isacharcolon}{\kern0pt}\isanewline}%
\SNIP{definition:OclAsTypeParameter-NumericParameter-1}{%
\ \ \ \ \ \ {\isachardoublequoteopen}{\isacharparenleft}{\kern0pt}X{\isacharcolon}{\kern0pt}{\isacharcolon}{\kern0pt}NumericParameter{\isacharparenright}{\kern0pt}\ {\isachardot}{\kern0pt}oclAsType{\isacharparenleft}{\kern0pt}Parameter{\isacharparenright}{\kern0pt}\ {\isasymequiv}\isanewline}%
\SNIP{definition:OclAsTypeParameter-NumericParameter-2}{%
\ \ \ \ \ \ \ \ \ \ \ \ \ \ \ \ {\isacharparenleft}{\kern0pt}{\isasymlambda}{\isasymtau}\ {\isachardot}{\kern0pt}\ case\ X\ {\isasymtau}\ of\isanewline}%
\SNIP{definition:OclAsTypeParameter-NumericParameter-3}{%
\ \ \ \ \ \ \ \ \ \ \ \ \ \ \ \ \ \ \ \ \ \ \ \ \ \ {\isasymbottom}\ {\isasymRightarrow}\ invalid\ {\isasymtau}\isanewline}%
\SNIP{definition:OclAsTypeParameter-NumericParameter-4}{%
\ \ \ \ \ \ \ \ \ \ \ \ \ \ \ \ \ \ \ \ \ \ \ {\isacharbar}{\kern0pt}\ {\isasymlfloor}{\isasymbottom}{\isasymrfloor}\ {\isasymRightarrow}\ null\ {\isasymtau}\isanewline}%
\SNIP{definition:OclAsTypeParameter-NumericParameter-5}{%
\ \ \ \ \ \ \ \ \ \ \ \ \ \ \ \ \ \ \ \ \ \ \ {\isacharbar}{\kern0pt}\ {\isasymlfloor}{\isasymlfloor}mk\isactrlsub N\isactrlsub u\isactrlsub m\isactrlsub e\isactrlsub r\isactrlsub i\isactrlsub c\isactrlsub P\isactrlsub a\isactrlsub r\isactrlsub a\isactrlsub m\isactrlsub e\isactrlsub t\isactrlsub e\isactrlsub r\ oid\ a\ b\ c\ {\isacharunderscore}{\kern0pt}\ {\isacharunderscore}{\kern0pt}{\isasymrfloor}{\isasymrfloor}\ {\isasymRightarrow}\isanewline}%
\SNIP{definition:OclAsTypeParameter-NumericParameter-6}{%
\ \ \ \ \ \ \ \ \ \ \ \ \ \ \ \ \ \ \ \ \ \ \ \ \ \ \ \ {\isasymlfloor}{\isasymlfloor}mk\isactrlsub P\isactrlsub a\isactrlsub r\isactrlsub a\isactrlsub m\isactrlsub e\isactrlsub t\isactrlsub e\isactrlsub r\ oid\ a\ b\ c{\isasymrfloor}{\isasymrfloor}{\isacharparenright}{\kern0pt}{\isachardoublequoteclose}}%
\SNIP{end:8dea1c-0}{%
\setisabellecontext{Brake{\isacharunderscore}{\kern0pt}System}%
\isakeywordTWO{end}\isamarkupfalse%
}%
\SNIP{overloading:OclAsTypeParameter-0}{%
\setisabellecontext{Brake{\isacharunderscore}{\kern0pt}System}%
\isakeywordONE{overloading}\isamarkupfalse%
\ OclAsType\isactrlsub P\isactrlsub a\isactrlsub r\isactrlsub a\isactrlsub m\isactrlsub e\isactrlsub t\isactrlsub e\isactrlsub r\ {\isasymequiv}\isanewline}%
\SNIP{overloading:OclAsTypeParameter-1}{%
\ \ {\isachardoublequoteopen}OclAsType\isactrlsub P\isactrlsub a\isactrlsub r\isactrlsub a\isactrlsub m\isactrlsub e\isactrlsub t\isactrlsub e\isactrlsub r\ {\isacharcolon}{\kern0pt}{\isacharcolon}{\kern0pt}\ StringParameter\ {\isasymRightarrow}\ Parameter{\isachardoublequoteclose}\isanewline}%
\SNIP{overloading:OclAsTypeParameter-2}{%
\isakeywordTWO{begin}}%
\SNIP{definition:OclAsTypeParameter-StringParameter-0}{%
\setisabellecontext{Brake{\isacharunderscore}{\kern0pt}System}%
\isakeywordONE{definition}\isamarkupfalse%
\ OclAsType\isactrlsub P\isactrlsub a\isactrlsub r\isactrlsub a\isactrlsub m\isactrlsub e\isactrlsub t\isactrlsub e\isactrlsub r{\isacharunderscore}{\kern0pt}StringParameter{\isacharcolon}{\kern0pt}\isanewline}%
\SNIP{definition:OclAsTypeParameter-StringParameter-1}{%
\ \ \ \ \ \ {\isachardoublequoteopen}{\isacharparenleft}{\kern0pt}X{\isacharcolon}{\kern0pt}{\isacharcolon}{\kern0pt}StringParameter{\isacharparenright}{\kern0pt}\ {\isachardot}{\kern0pt}oclAsType{\isacharparenleft}{\kern0pt}Parameter{\isacharparenright}{\kern0pt}\ {\isasymequiv}\isanewline}%
\SNIP{definition:OclAsTypeParameter-StringParameter-2}{%
\ \ \ \ \ \ \ \ \ \ \ \ \ \ \ \ {\isacharparenleft}{\kern0pt}{\isasymlambda}{\isasymtau}\ {\isachardot}{\kern0pt}\ case\ X\ {\isasymtau}\ of\isanewline}%
\SNIP{definition:OclAsTypeParameter-StringParameter-3}{%
\ \ \ \ \ \ \ \ \ \ \ \ \ \ \ \ \ \ \ \ \ \ \ \ \ \ {\isasymbottom}\ {\isasymRightarrow}\ invalid\ {\isasymtau}\isanewline}%
\SNIP{definition:OclAsTypeParameter-StringParameter-4}{%
\ \ \ \ \ \ \ \ \ \ \ \ \ \ \ \ \ \ \ \ \ \ \ {\isacharbar}{\kern0pt}\ {\isasymlfloor}{\isasymbottom}{\isasymrfloor}\ {\isasymRightarrow}\ null\ {\isasymtau}\isanewline}%
\SNIP{definition:OclAsTypeParameter-StringParameter-5}{%
\ \ \ \ \ \ \ \ \ \ \ \ \ \ \ \ \ \ \ \ \ \ \ {\isacharbar}{\kern0pt}\ {\isasymlfloor}{\isasymlfloor}mk\isactrlsub S\isactrlsub t\isactrlsub r\isactrlsub i\isactrlsub n\isactrlsub g\isactrlsub P\isactrlsub a\isactrlsub r\isactrlsub a\isactrlsub m\isactrlsub e\isactrlsub t\isactrlsub e\isactrlsub r\ oid\ a\ b\ c\ {\isacharunderscore}{\kern0pt}\ {\isacharunderscore}{\kern0pt}{\isasymrfloor}{\isasymrfloor}\ {\isasymRightarrow}\isanewline}%
\SNIP{definition:OclAsTypeParameter-StringParameter-6}{%
\ \ \ \ \ \ \ \ \ \ \ \ \ \ \ \ \ \ \ \ \ \ \ \ \ \ \ \ {\isasymlfloor}{\isasymlfloor}mk\isactrlsub P\isactrlsub a\isactrlsub r\isactrlsub a\isactrlsub m\isactrlsub e\isactrlsub t\isactrlsub e\isactrlsub r\ oid\ a\ b\ c{\isasymrfloor}{\isasymrfloor}{\isacharparenright}{\kern0pt}{\isachardoublequoteclose}}%
\SNIP{end:8dea1c-0}{%
\setisabellecontext{Brake{\isacharunderscore}{\kern0pt}System}%
\isakeywordTWO{end}\isamarkupfalse%
}%
\SNIP{overloading:OclAsTypeParameter-0}{%
\setisabellecontext{Brake{\isacharunderscore}{\kern0pt}System}%
\isakeywordONE{overloading}\isamarkupfalse%
\ OclAsType\isactrlsub P\isactrlsub a\isactrlsub r\isactrlsub a\isactrlsub m\isactrlsub e\isactrlsub t\isactrlsub e\isactrlsub r\ {\isasymequiv}\isanewline}%
\SNIP{overloading:OclAsTypeParameter-1}{%
\ \ {\isachardoublequoteopen}OclAsType\isactrlsub P\isactrlsub a\isactrlsub r\isactrlsub a\isactrlsub m\isactrlsub e\isactrlsub t\isactrlsub e\isactrlsub r\ {\isacharcolon}{\kern0pt}{\isacharcolon}{\kern0pt}\ BooleanParameter\ {\isasymRightarrow}\ Parameter{\isachardoublequoteclose}\isanewline}%
\SNIP{overloading:OclAsTypeParameter-2}{%
\isakeywordTWO{begin}}%
\SNIP{definition:OclAsTypeParameter-BooleanParameter-0}{%
\setisabellecontext{Brake{\isacharunderscore}{\kern0pt}System}%
\isakeywordONE{definition}\isamarkupfalse%
\ OclAsType\isactrlsub P\isactrlsub a\isactrlsub r\isactrlsub a\isactrlsub m\isactrlsub e\isactrlsub t\isactrlsub e\isactrlsub r{\isacharunderscore}{\kern0pt}BooleanParameter{\isacharcolon}{\kern0pt}\isanewline}%
\SNIP{definition:OclAsTypeParameter-BooleanParameter-1}{%
\ \ \ \ \ \ {\isachardoublequoteopen}{\isacharparenleft}{\kern0pt}X{\isacharcolon}{\kern0pt}{\isacharcolon}{\kern0pt}BooleanParameter{\isacharparenright}{\kern0pt}\ {\isachardot}{\kern0pt}oclAsType{\isacharparenleft}{\kern0pt}Parameter{\isacharparenright}{\kern0pt}\ {\isasymequiv}\isanewline}%
\SNIP{definition:OclAsTypeParameter-BooleanParameter-2}{%
\ \ \ \ \ \ \ \ \ \ \ \ \ \ \ \ {\isacharparenleft}{\kern0pt}{\isasymlambda}{\isasymtau}\ {\isachardot}{\kern0pt}\ case\ X\ {\isasymtau}\ of\isanewline}%
\SNIP{definition:OclAsTypeParameter-BooleanParameter-3}{%
\ \ \ \ \ \ \ \ \ \ \ \ \ \ \ \ \ \ \ \ \ \ \ \ \ \ {\isasymbottom}\ {\isasymRightarrow}\ invalid\ {\isasymtau}\isanewline}%
\SNIP{definition:OclAsTypeParameter-BooleanParameter-4}{%
\ \ \ \ \ \ \ \ \ \ \ \ \ \ \ \ \ \ \ \ \ \ \ {\isacharbar}{\kern0pt}\ {\isasymlfloor}{\isasymbottom}{\isasymrfloor}\ {\isasymRightarrow}\ null\ {\isasymtau}\isanewline}%
\SNIP{definition:OclAsTypeParameter-BooleanParameter-5}{%
\ \ \ \ \ \ \ \ \ \ \ \ \ \ \ \ \ \ \ \ \ \ \ {\isacharbar}{\kern0pt}\ {\isasymlfloor}{\isasymlfloor}mk\isactrlsub B\isactrlsub o\isactrlsub o\isactrlsub l\isactrlsub e\isactrlsub a\isactrlsub n\isactrlsub P\isactrlsub a\isactrlsub r\isactrlsub a\isactrlsub m\isactrlsub e\isactrlsub t\isactrlsub e\isactrlsub r\ oid\ a\ b\ c\ {\isacharunderscore}{\kern0pt}{\isasymrfloor}{\isasymrfloor}\ {\isasymRightarrow}\isanewline}%
\SNIP{definition:OclAsTypeParameter-BooleanParameter-6}{%
\ \ \ \ \ \ \ \ \ \ \ \ \ \ \ \ \ \ \ \ \ \ \ \ \ \ \ \ {\isasymlfloor}{\isasymlfloor}mk\isactrlsub P\isactrlsub a\isactrlsub r\isactrlsub a\isactrlsub m\isactrlsub e\isactrlsub t\isactrlsub e\isactrlsub r\ oid\ a\ b\ c{\isasymrfloor}{\isasymrfloor}{\isacharparenright}{\kern0pt}{\isachardoublequoteclose}}%
\SNIP{end:8dea1c-0}{%
\setisabellecontext{Brake{\isacharunderscore}{\kern0pt}System}%
\isakeywordTWO{end}\isamarkupfalse%
}%
\SNIP{subsubsection:05c088-0}{%
\setisabellecontext{Brake{\isacharunderscore}{\kern0pt}System}%
\isadelimdocument
\endisadelimdocument
\isatagdocument
Context Passing\isamarkuptrue%
\endisatagdocument
\isadelimdocument
\endisadelimdocument
}%
\SNIP{lemma:cp-OclAsTypeBrakeComponent-BrakeComponent-BrakeComponent-0}{%
\setisabellecontext{Brake{\isacharunderscore}{\kern0pt}System}%
\isakeywordONE{lemma}\isamarkupfalse%
\ cp{\isacharunderscore}{\kern0pt}OclAsType\isactrlsub B\isactrlsub r\isactrlsub a\isactrlsub k\isactrlsub e\isactrlsub C\isactrlsub o\isactrlsub m\isactrlsub p\isactrlsub o\isactrlsub n\isactrlsub e\isactrlsub n\isactrlsub t{\isacharunderscore}{\kern0pt}BrakeComponent{\isacharunderscore}{\kern0pt}BrakeComponent{\isacharcolon}{\kern0pt}\isanewline}%
\SNIP{lemma:cp-OclAsTypeBrakeComponent-BrakeComponent-BrakeComponent-1}{%
\ \ {\isachardoublequoteopen}cp\ P\ {\isasymLongrightarrow}\ cp{\isacharparenleft}{\kern0pt}{\isasymlambda}X\ {\isachardot}{\kern0pt}\ {\isacharparenleft}{\kern0pt}P\ {\isacharparenleft}{\kern0pt}X\ {\isacharcolon}{\kern0pt}{\isacharcolon}{\kern0pt}BrakeComponent{\isacharparenright}{\kern0pt}{\isacharcolon}{\kern0pt}{\isacharcolon}{\kern0pt}BrakeComponent{\isacharparenright}{\kern0pt}\ {\isachardot}{\kern0pt}oclAsType{\isacharparenleft}{\kern0pt}BrakeComponent{\isacharparenright}{\kern0pt}{\isacharparenright}{\kern0pt}{\isachardoublequoteclose}\isadelimproof
\endisadelimproof
\isanewline}%
\SNIP{lemma:cp-OclAsTypeBrakeComponent-BrakeComponent-BrakeComponent-2}{%
\isadelimproof
\ \ \endisadelimproof
\isatagproof
\isakeywordONE{by}\isamarkupfalse%
{\isacharparenleft}{\kern0pt}rule\ cpI{\isadigit{1}}{\isacharcomma}{\kern0pt}\ simp{\isacharunderscore}{\kern0pt}all\ add{\isacharcolon}{\kern0pt}\ OclAsType\isactrlsub B\isactrlsub r\isactrlsub a\isactrlsub k\isactrlsub e\isactrlsub C\isactrlsub o\isactrlsub m\isactrlsub p\isactrlsub o\isactrlsub n\isactrlsub e\isactrlsub n\isactrlsub t{\isacharunderscore}{\kern0pt}BrakeComponent{\isacharparenright}{\kern0pt}\endisatagproof
\isadelimproof
\endisadelimproof
}%
\SNIP{lemma:cp-OclAsTypeABSSensor-ABSSensor-ABSSensor-0}{%
\setisabellecontext{Brake{\isacharunderscore}{\kern0pt}System}%
\isakeywordONE{lemma}\isamarkupfalse%
\ cp{\isacharunderscore}{\kern0pt}OclAsType\isactrlsub A\isactrlsub B\isactrlsub S\isactrlsub S\isactrlsub e\isactrlsub n\isactrlsub s\isactrlsub o\isactrlsub r{\isacharunderscore}{\kern0pt}ABSSensor{\isacharunderscore}{\kern0pt}ABSSensor{\isacharcolon}{\kern0pt}\isanewline}%
\SNIP{lemma:cp-OclAsTypeABSSensor-ABSSensor-ABSSensor-1}{%
\ \ {\isachardoublequoteopen}cp\ P\ {\isasymLongrightarrow}\ cp{\isacharparenleft}{\kern0pt}{\isasymlambda}X\ {\isachardot}{\kern0pt}\ {\isacharparenleft}{\kern0pt}P\ {\isacharparenleft}{\kern0pt}X\ {\isacharcolon}{\kern0pt}{\isacharcolon}{\kern0pt}ABSSensor{\isacharparenright}{\kern0pt}{\isacharcolon}{\kern0pt}{\isacharcolon}{\kern0pt}ABSSensor{\isacharparenright}{\kern0pt}\ {\isachardot}{\kern0pt}oclAsType{\isacharparenleft}{\kern0pt}ABSSensor{\isacharparenright}{\kern0pt}{\isacharparenright}{\kern0pt}{\isachardoublequoteclose}\isadelimproof
\endisadelimproof
\isanewline}%
\SNIP{lemma:cp-OclAsTypeABSSensor-ABSSensor-ABSSensor-2}{%
\isadelimproof
\ \ \endisadelimproof
\isatagproof
\isakeywordONE{by}\isamarkupfalse%
{\isacharparenleft}{\kern0pt}rule\ cpI{\isadigit{1}}{\isacharcomma}{\kern0pt}\ simp{\isacharunderscore}{\kern0pt}all\ add{\isacharcolon}{\kern0pt}\ OclAsType\isactrlsub A\isactrlsub B\isactrlsub S\isactrlsub S\isactrlsub e\isactrlsub n\isactrlsub s\isactrlsub o\isactrlsub r{\isacharunderscore}{\kern0pt}ABSSensor{\isacharparenright}{\kern0pt}\endisatagproof
\isadelimproof
\endisadelimproof
}%
\SNIP{lemma:cp-OclAsTypeBrakeCaliper-BrakeCaliper-BrakeCaliper-0}{%
\setisabellecontext{Brake{\isacharunderscore}{\kern0pt}System}%
\isakeywordONE{lemma}\isamarkupfalse%
\ cp{\isacharunderscore}{\kern0pt}OclAsType\isactrlsub B\isactrlsub r\isactrlsub a\isactrlsub k\isactrlsub e\isactrlsub C\isactrlsub a\isactrlsub l\isactrlsub i\isactrlsub p\isactrlsub e\isactrlsub r{\isacharunderscore}{\kern0pt}BrakeCaliper{\isacharunderscore}{\kern0pt}BrakeCaliper{\isacharcolon}{\kern0pt}\isanewline}%
\SNIP{lemma:cp-OclAsTypeBrakeCaliper-BrakeCaliper-BrakeCaliper-1}{%
\ \ {\isachardoublequoteopen}cp\ P\ {\isasymLongrightarrow}\ cp{\isacharparenleft}{\kern0pt}{\isasymlambda}X\ {\isachardot}{\kern0pt}\ {\isacharparenleft}{\kern0pt}P\ {\isacharparenleft}{\kern0pt}X\ {\isacharcolon}{\kern0pt}{\isacharcolon}{\kern0pt}BrakeCaliper{\isacharparenright}{\kern0pt}{\isacharcolon}{\kern0pt}{\isacharcolon}{\kern0pt}BrakeCaliper{\isacharparenright}{\kern0pt}\ {\isachardot}{\kern0pt}oclAsType{\isacharparenleft}{\kern0pt}BrakeCaliper{\isacharparenright}{\kern0pt}{\isacharparenright}{\kern0pt}{\isachardoublequoteclose}\isadelimproof
\endisadelimproof
\isanewline}%
\SNIP{lemma:cp-OclAsTypeBrakeCaliper-BrakeCaliper-BrakeCaliper-2}{%
\isadelimproof
\ \ \endisadelimproof
\isatagproof
\isakeywordONE{by}\isamarkupfalse%
{\isacharparenleft}{\kern0pt}rule\ cpI{\isadigit{1}}{\isacharcomma}{\kern0pt}\ simp{\isacharunderscore}{\kern0pt}all\ add{\isacharcolon}{\kern0pt}\ OclAsType\isactrlsub B\isactrlsub r\isactrlsub a\isactrlsub k\isactrlsub e\isactrlsub C\isactrlsub a\isactrlsub l\isactrlsub i\isactrlsub p\isactrlsub e\isactrlsub r{\isacharunderscore}{\kern0pt}BrakeCaliper{\isacharparenright}{\kern0pt}\endisatagproof
\isadelimproof
\endisadelimproof
}%
\SNIP{lemma:cp-OclAsTypeBrakeHose-BrakeHose-BrakeHose-0}{%
\setisabellecontext{Brake{\isacharunderscore}{\kern0pt}System}%
\isakeywordONE{lemma}\isamarkupfalse%
\ cp{\isacharunderscore}{\kern0pt}OclAsType\isactrlsub B\isactrlsub r\isactrlsub a\isactrlsub k\isactrlsub e\isactrlsub H\isactrlsub o\isactrlsub s\isactrlsub e{\isacharunderscore}{\kern0pt}BrakeHose{\isacharunderscore}{\kern0pt}BrakeHose{\isacharcolon}{\kern0pt}\isanewline}%
\SNIP{lemma:cp-OclAsTypeBrakeHose-BrakeHose-BrakeHose-1}{%
\ \ {\isachardoublequoteopen}cp\ P\ {\isasymLongrightarrow}\ cp{\isacharparenleft}{\kern0pt}{\isasymlambda}X\ {\isachardot}{\kern0pt}\ {\isacharparenleft}{\kern0pt}P\ {\isacharparenleft}{\kern0pt}X\ {\isacharcolon}{\kern0pt}{\isacharcolon}{\kern0pt}BrakeHose{\isacharparenright}{\kern0pt}{\isacharcolon}{\kern0pt}{\isacharcolon}{\kern0pt}BrakeHose{\isacharparenright}{\kern0pt}\ {\isachardot}{\kern0pt}oclAsType{\isacharparenleft}{\kern0pt}BrakeHose{\isacharparenright}{\kern0pt}{\isacharparenright}{\kern0pt}{\isachardoublequoteclose}\isadelimproof
\endisadelimproof
\isanewline}%
\SNIP{lemma:cp-OclAsTypeBrakeHose-BrakeHose-BrakeHose-2}{%
\isadelimproof
\ \ \endisadelimproof
\isatagproof
\isakeywordONE{by}\isamarkupfalse%
{\isacharparenleft}{\kern0pt}rule\ cpI{\isadigit{1}}{\isacharcomma}{\kern0pt}\ simp{\isacharunderscore}{\kern0pt}all\ add{\isacharcolon}{\kern0pt}\ OclAsType\isactrlsub B\isactrlsub r\isactrlsub a\isactrlsub k\isactrlsub e\isactrlsub H\isactrlsub o\isactrlsub s\isactrlsub e{\isacharunderscore}{\kern0pt}BrakeHose{\isacharparenright}{\kern0pt}\endisatagproof
\isadelimproof
\endisadelimproof
}%
\SNIP{lemma:cp-OclAsTypeBrakeDisk-BrakeDisk-BrakeDisk-0}{%
\setisabellecontext{Brake{\isacharunderscore}{\kern0pt}System}%
\isakeywordONE{lemma}\isamarkupfalse%
\ cp{\isacharunderscore}{\kern0pt}OclAsType\isactrlsub B\isactrlsub r\isactrlsub a\isactrlsub k\isactrlsub e\isactrlsub D\isactrlsub i\isactrlsub s\isactrlsub k{\isacharunderscore}{\kern0pt}BrakeDisk{\isacharunderscore}{\kern0pt}BrakeDisk{\isacharcolon}{\kern0pt}\isanewline}%
\SNIP{lemma:cp-OclAsTypeBrakeDisk-BrakeDisk-BrakeDisk-1}{%
\ \ {\isachardoublequoteopen}cp\ P\ {\isasymLongrightarrow}\ cp{\isacharparenleft}{\kern0pt}{\isasymlambda}X\ {\isachardot}{\kern0pt}\ {\isacharparenleft}{\kern0pt}P\ {\isacharparenleft}{\kern0pt}X\ {\isacharcolon}{\kern0pt}{\isacharcolon}{\kern0pt}BrakeDisk{\isacharparenright}{\kern0pt}{\isacharcolon}{\kern0pt}{\isacharcolon}{\kern0pt}BrakeDisk{\isacharparenright}{\kern0pt}\ {\isachardot}{\kern0pt}oclAsType{\isacharparenleft}{\kern0pt}BrakeDisk{\isacharparenright}{\kern0pt}{\isacharparenright}{\kern0pt}{\isachardoublequoteclose}\isadelimproof
\endisadelimproof
\isanewline}%
\SNIP{lemma:cp-OclAsTypeBrakeDisk-BrakeDisk-BrakeDisk-2}{%
\isadelimproof
\ \ \endisadelimproof
\isatagproof
\isakeywordONE{by}\isamarkupfalse%
{\isacharparenleft}{\kern0pt}rule\ cpI{\isadigit{1}}{\isacharcomma}{\kern0pt}\ simp{\isacharunderscore}{\kern0pt}all\ add{\isacharcolon}{\kern0pt}\ OclAsType\isactrlsub B\isactrlsub r\isactrlsub a\isactrlsub k\isactrlsub e\isactrlsub D\isactrlsub i\isactrlsub s\isactrlsub k{\isacharunderscore}{\kern0pt}BrakeDisk{\isacharparenright}{\kern0pt}\endisatagproof
\isadelimproof
\endisadelimproof
}%
\SNIP{lemma:cp-OclAsTypeBrakePad-BrakePad-BrakePad-0}{%
\setisabellecontext{Brake{\isacharunderscore}{\kern0pt}System}%
\isakeywordONE{lemma}\isamarkupfalse%
\ cp{\isacharunderscore}{\kern0pt}OclAsType\isactrlsub B\isactrlsub r\isactrlsub a\isactrlsub k\isactrlsub e\isactrlsub P\isactrlsub a\isactrlsub d{\isacharunderscore}{\kern0pt}BrakePad{\isacharunderscore}{\kern0pt}BrakePad{\isacharcolon}{\kern0pt}\isanewline}%
\SNIP{lemma:cp-OclAsTypeBrakePad-BrakePad-BrakePad-1}{%
\ \ {\isachardoublequoteopen}cp\ P\ {\isasymLongrightarrow}\ cp{\isacharparenleft}{\kern0pt}{\isasymlambda}X\ {\isachardot}{\kern0pt}\ {\isacharparenleft}{\kern0pt}P\ {\isacharparenleft}{\kern0pt}X\ {\isacharcolon}{\kern0pt}{\isacharcolon}{\kern0pt}BrakePad{\isacharparenright}{\kern0pt}{\isacharcolon}{\kern0pt}{\isacharcolon}{\kern0pt}BrakePad{\isacharparenright}{\kern0pt}\ {\isachardot}{\kern0pt}oclAsType{\isacharparenleft}{\kern0pt}BrakePad{\isacharparenright}{\kern0pt}{\isacharparenright}{\kern0pt}{\isachardoublequoteclose}\isadelimproof
\endisadelimproof
\isanewline}%
\SNIP{lemma:cp-OclAsTypeBrakePad-BrakePad-BrakePad-2}{%
\isadelimproof
\ \ \endisadelimproof
\isatagproof
\isakeywordONE{by}\isamarkupfalse%
{\isacharparenleft}{\kern0pt}rule\ cpI{\isadigit{1}}{\isacharcomma}{\kern0pt}\ simp{\isacharunderscore}{\kern0pt}all\ add{\isacharcolon}{\kern0pt}\ OclAsType\isactrlsub B\isactrlsub r\isactrlsub a\isactrlsub k\isactrlsub e\isactrlsub P\isactrlsub a\isactrlsub d{\isacharunderscore}{\kern0pt}BrakePad{\isacharparenright}{\kern0pt}\endisatagproof
\isadelimproof
\endisadelimproof
}%
\SNIP{lemma:cp-OclAsTypeNumericParameter-NumericParameter-NumericParameter-0}{%
\setisabellecontext{Brake{\isacharunderscore}{\kern0pt}System}%
\isakeywordONE{lemma}\isamarkupfalse%
\ cp{\isacharunderscore}{\kern0pt}OclAsType\isactrlsub N\isactrlsub u\isactrlsub m\isactrlsub e\isactrlsub r\isactrlsub i\isactrlsub c\isactrlsub P\isactrlsub a\isactrlsub r\isactrlsub a\isactrlsub m\isactrlsub e\isactrlsub t\isactrlsub e\isactrlsub r{\isacharunderscore}{\kern0pt}NumericParameter{\isacharunderscore}{\kern0pt}NumericParameter{\isacharcolon}{\kern0pt}\isanewline}%
\SNIP{lemma:cp-OclAsTypeNumericParameter-NumericParameter-NumericParameter-1}{%
\ \ {\isachardoublequoteopen}cp\ P\ {\isasymLongrightarrow}\ cp{\isacharparenleft}{\kern0pt}{\isasymlambda}X\ {\isachardot}{\kern0pt}\ {\isacharparenleft}{\kern0pt}P\ {\isacharparenleft}{\kern0pt}X\ {\isacharcolon}{\kern0pt}{\isacharcolon}{\kern0pt}NumericParameter{\isacharparenright}{\kern0pt}{\isacharcolon}{\kern0pt}{\isacharcolon}{\kern0pt}NumericParameter{\isacharparenright}{\kern0pt}\ {\isachardot}{\kern0pt}oclAsType{\isacharparenleft}{\kern0pt}NumericParameter{\isacharparenright}{\kern0pt}{\isacharparenright}{\kern0pt}{\isachardoublequoteclose}\isadelimproof
\endisadelimproof
\isanewline}%
\SNIP{lemma:cp-OclAsTypeNumericParameter-NumericParameter-NumericParameter-2}{%
\isadelimproof
\ \ \endisadelimproof
\isatagproof
\isakeywordONE{by}\isamarkupfalse%
{\isacharparenleft}{\kern0pt}rule\ cpI{\isadigit{1}}{\isacharcomma}{\kern0pt}\ simp{\isacharunderscore}{\kern0pt}all\ add{\isacharcolon}{\kern0pt}\ OclAsType\isactrlsub N\isactrlsub u\isactrlsub m\isactrlsub e\isactrlsub r\isactrlsub i\isactrlsub c\isactrlsub P\isactrlsub a\isactrlsub r\isactrlsub a\isactrlsub m\isactrlsub e\isactrlsub t\isactrlsub e\isactrlsub r{\isacharunderscore}{\kern0pt}NumericParameter{\isacharparenright}{\kern0pt}\endisatagproof
\isadelimproof
\endisadelimproof
}%
\SNIP{lemma:cp-OclAsTypeStringParameter-StringParameter-StringParameter-0}{%
\setisabellecontext{Brake{\isacharunderscore}{\kern0pt}System}%
\isakeywordONE{lemma}\isamarkupfalse%
\ cp{\isacharunderscore}{\kern0pt}OclAsType\isactrlsub S\isactrlsub t\isactrlsub r\isactrlsub i\isactrlsub n\isactrlsub g\isactrlsub P\isactrlsub a\isactrlsub r\isactrlsub a\isactrlsub m\isactrlsub e\isactrlsub t\isactrlsub e\isactrlsub r{\isacharunderscore}{\kern0pt}StringParameter{\isacharunderscore}{\kern0pt}StringParameter{\isacharcolon}{\kern0pt}\isanewline}%
\SNIP{lemma:cp-OclAsTypeStringParameter-StringParameter-StringParameter-1}{%
\ \ {\isachardoublequoteopen}cp\ P\ {\isasymLongrightarrow}\ cp{\isacharparenleft}{\kern0pt}{\isasymlambda}X\ {\isachardot}{\kern0pt}\ {\isacharparenleft}{\kern0pt}P\ {\isacharparenleft}{\kern0pt}X\ {\isacharcolon}{\kern0pt}{\isacharcolon}{\kern0pt}StringParameter{\isacharparenright}{\kern0pt}{\isacharcolon}{\kern0pt}{\isacharcolon}{\kern0pt}StringParameter{\isacharparenright}{\kern0pt}\ {\isachardot}{\kern0pt}oclAsType{\isacharparenleft}{\kern0pt}StringParameter{\isacharparenright}{\kern0pt}{\isacharparenright}{\kern0pt}{\isachardoublequoteclose}\isadelimproof
\endisadelimproof
\isanewline}%
\SNIP{lemma:cp-OclAsTypeStringParameter-StringParameter-StringParameter-2}{%
\isadelimproof
\ \ \endisadelimproof
\isatagproof
\isakeywordONE{by}\isamarkupfalse%
{\isacharparenleft}{\kern0pt}rule\ cpI{\isadigit{1}}{\isacharcomma}{\kern0pt}\ simp{\isacharunderscore}{\kern0pt}all\ add{\isacharcolon}{\kern0pt}\ OclAsType\isactrlsub S\isactrlsub t\isactrlsub r\isactrlsub i\isactrlsub n\isactrlsub g\isactrlsub P\isactrlsub a\isactrlsub r\isactrlsub a\isactrlsub m\isactrlsub e\isactrlsub t\isactrlsub e\isactrlsub r{\isacharunderscore}{\kern0pt}StringParameter{\isacharparenright}{\kern0pt}\endisatagproof
\isadelimproof
\endisadelimproof
}%
\SNIP{lemma:cp-OclAsTypeBooleanParameter-BooleanParameter-BooleanParameter-0}{%
\setisabellecontext{Brake{\isacharunderscore}{\kern0pt}System}%
\isakeywordONE{lemma}\isamarkupfalse%
\ cp{\isacharunderscore}{\kern0pt}OclAsType\isactrlsub B\isactrlsub o\isactrlsub o\isactrlsub l\isactrlsub e\isactrlsub a\isactrlsub n\isactrlsub P\isactrlsub a\isactrlsub r\isactrlsub a\isactrlsub m\isactrlsub e\isactrlsub t\isactrlsub e\isactrlsub r{\isacharunderscore}{\kern0pt}BooleanParameter{\isacharunderscore}{\kern0pt}BooleanParameter{\isacharcolon}{\kern0pt}\isanewline}%
\SNIP{lemma:cp-OclAsTypeBooleanParameter-BooleanParameter-BooleanParameter-1}{%
\ \ {\isachardoublequoteopen}cp\ P\ {\isasymLongrightarrow}\ cp{\isacharparenleft}{\kern0pt}{\isasymlambda}X\ {\isachardot}{\kern0pt}\ {\isacharparenleft}{\kern0pt}P\ {\isacharparenleft}{\kern0pt}X\ {\isacharcolon}{\kern0pt}{\isacharcolon}{\kern0pt}BooleanParameter{\isacharparenright}{\kern0pt}{\isacharcolon}{\kern0pt}{\isacharcolon}{\kern0pt}BooleanParameter{\isacharparenright}{\kern0pt}\ {\isachardot}{\kern0pt}oclAsType{\isacharparenleft}{\kern0pt}BooleanParameter{\isacharparenright}{\kern0pt}{\isacharparenright}{\kern0pt}{\isachardoublequoteclose}\isadelimproof
\endisadelimproof
\isanewline}%
\SNIP{lemma:cp-OclAsTypeBooleanParameter-BooleanParameter-BooleanParameter-2}{%
\isadelimproof
\ \ \endisadelimproof
\isatagproof
\isakeywordONE{by}\isamarkupfalse%
{\isacharparenleft}{\kern0pt}rule\ cpI{\isadigit{1}}{\isacharcomma}{\kern0pt}\ simp{\isacharunderscore}{\kern0pt}all\ add{\isacharcolon}{\kern0pt}\ OclAsType\isactrlsub B\isactrlsub o\isactrlsub o\isactrlsub l\isactrlsub e\isactrlsub a\isactrlsub n\isactrlsub P\isactrlsub a\isactrlsub r\isactrlsub a\isactrlsub m\isactrlsub e\isactrlsub t\isactrlsub e\isactrlsub r{\isacharunderscore}{\kern0pt}BooleanParameter{\isacharparenright}{\kern0pt}\endisatagproof
\isadelimproof
\endisadelimproof
}%
\SNIP{lemma:cp-OclAsTypeBrakeComponent-ABSSensor-ABSSensor-0}{%
\setisabellecontext{Brake{\isacharunderscore}{\kern0pt}System}%
\isakeywordONE{lemma}\isamarkupfalse%
\ cp{\isacharunderscore}{\kern0pt}OclAsType\isactrlsub B\isactrlsub r\isactrlsub a\isactrlsub k\isactrlsub e\isactrlsub C\isactrlsub o\isactrlsub m\isactrlsub p\isactrlsub o\isactrlsub n\isactrlsub e\isactrlsub n\isactrlsub t{\isacharunderscore}{\kern0pt}ABSSensor{\isacharunderscore}{\kern0pt}ABSSensor{\isacharcolon}{\kern0pt}\isanewline}%
\SNIP{lemma:cp-OclAsTypeBrakeComponent-ABSSensor-ABSSensor-1}{%
\ \ {\isachardoublequoteopen}cp\ P\ {\isasymLongrightarrow}\ cp{\isacharparenleft}{\kern0pt}{\isasymlambda}X\ {\isachardot}{\kern0pt}\ {\isacharparenleft}{\kern0pt}P\ {\isacharparenleft}{\kern0pt}X\ {\isacharcolon}{\kern0pt}{\isacharcolon}{\kern0pt}ABSSensor{\isacharparenright}{\kern0pt}{\isacharcolon}{\kern0pt}{\isacharcolon}{\kern0pt}ABSSensor{\isacharparenright}{\kern0pt}\ {\isachardot}{\kern0pt}oclAsType{\isacharparenleft}{\kern0pt}BrakeComponent{\isacharparenright}{\kern0pt}{\isacharparenright}{\kern0pt}{\isachardoublequoteclose}\isadelimproof
\endisadelimproof
\isanewline}%
\SNIP{lemma:cp-OclAsTypeBrakeComponent-ABSSensor-ABSSensor-2}{%
\isadelimproof
\ \ \endisadelimproof
\isatagproof
\isakeywordONE{by}\isamarkupfalse%
{\isacharparenleft}{\kern0pt}rule\ cpI{\isadigit{1}}{\isacharcomma}{\kern0pt}\ simp{\isacharunderscore}{\kern0pt}all\ add{\isacharcolon}{\kern0pt}\ OclAsType\isactrlsub B\isactrlsub r\isactrlsub a\isactrlsub k\isactrlsub e\isactrlsub C\isactrlsub o\isactrlsub m\isactrlsub p\isactrlsub o\isactrlsub n\isactrlsub e\isactrlsub n\isactrlsub t{\isacharunderscore}{\kern0pt}ABSSensor{\isacharparenright}{\kern0pt}\endisatagproof
\isadelimproof
\endisadelimproof
}%
\SNIP{lemma:cp-OclAsTypeBrakeComponent-ABSSensor-BrakeComponent-0}{%
\setisabellecontext{Brake{\isacharunderscore}{\kern0pt}System}%
\isakeywordONE{lemma}\isamarkupfalse%
\ cp{\isacharunderscore}{\kern0pt}OclAsType\isactrlsub B\isactrlsub r\isactrlsub a\isactrlsub k\isactrlsub e\isactrlsub C\isactrlsub o\isactrlsub m\isactrlsub p\isactrlsub o\isactrlsub n\isactrlsub e\isactrlsub n\isactrlsub t{\isacharunderscore}{\kern0pt}ABSSensor{\isacharunderscore}{\kern0pt}BrakeComponent{\isacharcolon}{\kern0pt}\isanewline}%
\SNIP{lemma:cp-OclAsTypeBrakeComponent-ABSSensor-BrakeComponent-1}{%
\ \ {\isachardoublequoteopen}cp\ P\ {\isasymLongrightarrow}\ cp{\isacharparenleft}{\kern0pt}{\isasymlambda}X\ {\isachardot}{\kern0pt}\ {\isacharparenleft}{\kern0pt}P\ {\isacharparenleft}{\kern0pt}X\ {\isacharcolon}{\kern0pt}{\isacharcolon}{\kern0pt}ABSSensor{\isacharparenright}{\kern0pt}{\isacharcolon}{\kern0pt}{\isacharcolon}{\kern0pt}BrakeComponent{\isacharparenright}{\kern0pt}\ {\isachardot}{\kern0pt}oclAsType{\isacharparenleft}{\kern0pt}BrakeComponent{\isacharparenright}{\kern0pt}{\isacharparenright}{\kern0pt}{\isachardoublequoteclose}\isadelimproof
\endisadelimproof
\isanewline}%
\SNIP{lemma:cp-OclAsTypeBrakeComponent-ABSSensor-BrakeComponent-2}{%
\isadelimproof
\ \ \endisadelimproof
\isatagproof
\isakeywordONE{by}\isamarkupfalse%
{\isacharparenleft}{\kern0pt}rule\ cpI{\isadigit{1}}{\isacharcomma}{\kern0pt}\ simp{\isacharunderscore}{\kern0pt}all\ add{\isacharcolon}{\kern0pt}\ OclAsType\isactrlsub B\isactrlsub r\isactrlsub a\isactrlsub k\isactrlsub e\isactrlsub C\isactrlsub o\isactrlsub m\isactrlsub p\isactrlsub o\isactrlsub n\isactrlsub e\isactrlsub n\isactrlsub t{\isacharunderscore}{\kern0pt}BrakeComponent{\isacharparenright}{\kern0pt}\endisatagproof
\isadelimproof
\endisadelimproof
}%
\SNIP{lemma:cp-OclAsTypeBrakeComponent-BrakeComponent-ABSSensor-0}{%
\setisabellecontext{Brake{\isacharunderscore}{\kern0pt}System}%
\isakeywordONE{lemma}\isamarkupfalse%
\ cp{\isacharunderscore}{\kern0pt}OclAsType\isactrlsub B\isactrlsub r\isactrlsub a\isactrlsub k\isactrlsub e\isactrlsub C\isactrlsub o\isactrlsub m\isactrlsub p\isactrlsub o\isactrlsub n\isactrlsub e\isactrlsub n\isactrlsub t{\isacharunderscore}{\kern0pt}BrakeComponent{\isacharunderscore}{\kern0pt}ABSSensor{\isacharcolon}{\kern0pt}\isanewline}%
\SNIP{lemma:cp-OclAsTypeBrakeComponent-BrakeComponent-ABSSensor-1}{%
\ \ {\isachardoublequoteopen}cp\ P\ {\isasymLongrightarrow}\ cp{\isacharparenleft}{\kern0pt}{\isasymlambda}X\ {\isachardot}{\kern0pt}\ {\isacharparenleft}{\kern0pt}P\ {\isacharparenleft}{\kern0pt}X\ {\isacharcolon}{\kern0pt}{\isacharcolon}{\kern0pt}BrakeComponent{\isacharparenright}{\kern0pt}{\isacharcolon}{\kern0pt}{\isacharcolon}{\kern0pt}ABSSensor{\isacharparenright}{\kern0pt}\ {\isachardot}{\kern0pt}oclAsType{\isacharparenleft}{\kern0pt}BrakeComponent{\isacharparenright}{\kern0pt}{\isacharparenright}{\kern0pt}{\isachardoublequoteclose}\isadelimproof
\endisadelimproof
\isanewline}%
\SNIP{lemma:cp-OclAsTypeBrakeComponent-BrakeComponent-ABSSensor-2}{%
\isadelimproof
\ \ \endisadelimproof
\isatagproof
\isakeywordONE{by}\isamarkupfalse%
{\isacharparenleft}{\kern0pt}rule\ cpI{\isadigit{1}}{\isacharcomma}{\kern0pt}\ simp{\isacharunderscore}{\kern0pt}all\ add{\isacharcolon}{\kern0pt}\ OclAsType\isactrlsub B\isactrlsub r\isactrlsub a\isactrlsub k\isactrlsub e\isactrlsub C\isactrlsub o\isactrlsub m\isactrlsub p\isactrlsub o\isactrlsub n\isactrlsub e\isactrlsub n\isactrlsub t{\isacharunderscore}{\kern0pt}ABSSensor{\isacharparenright}{\kern0pt}\endisatagproof
\isadelimproof
\endisadelimproof
}%
\SNIP{lemma:cp-OclAsTypeABSSensor-BrakeComponent-ABSSensor-0}{%
\setisabellecontext{Brake{\isacharunderscore}{\kern0pt}System}%
\isakeywordONE{lemma}\isamarkupfalse%
\ cp{\isacharunderscore}{\kern0pt}OclAsType\isactrlsub A\isactrlsub B\isactrlsub S\isactrlsub S\isactrlsub e\isactrlsub n\isactrlsub s\isactrlsub o\isactrlsub r{\isacharunderscore}{\kern0pt}BrakeComponent{\isacharunderscore}{\kern0pt}ABSSensor{\isacharcolon}{\kern0pt}\isanewline}%
\SNIP{lemma:cp-OclAsTypeABSSensor-BrakeComponent-ABSSensor-1}{%
\ \ {\isachardoublequoteopen}cp\ P\ {\isasymLongrightarrow}\ cp{\isacharparenleft}{\kern0pt}{\isasymlambda}X\ {\isachardot}{\kern0pt}\ {\isacharparenleft}{\kern0pt}P\ {\isacharparenleft}{\kern0pt}X\ {\isacharcolon}{\kern0pt}{\isacharcolon}{\kern0pt}BrakeComponent{\isacharparenright}{\kern0pt}{\isacharcolon}{\kern0pt}{\isacharcolon}{\kern0pt}ABSSensor{\isacharparenright}{\kern0pt}\ {\isachardot}{\kern0pt}oclAsType{\isacharparenleft}{\kern0pt}ABSSensor{\isacharparenright}{\kern0pt}{\isacharparenright}{\kern0pt}{\isachardoublequoteclose}\isadelimproof
\endisadelimproof
\isanewline}%
\SNIP{lemma:cp-OclAsTypeABSSensor-BrakeComponent-ABSSensor-2}{%
\isadelimproof
\ \ \endisadelimproof
\isatagproof
\isakeywordONE{by}\isamarkupfalse%
{\isacharparenleft}{\kern0pt}rule\ cpI{\isadigit{1}}{\isacharcomma}{\kern0pt}\ simp{\isacharunderscore}{\kern0pt}all\ add{\isacharcolon}{\kern0pt}\ OclAsType\isactrlsub A\isactrlsub B\isactrlsub S\isactrlsub S\isactrlsub e\isactrlsub n\isactrlsub s\isactrlsub o\isactrlsub r{\isacharunderscore}{\kern0pt}ABSSensor{\isacharparenright}{\kern0pt}\endisatagproof
\isadelimproof
\endisadelimproof
}%
\SNIP{lemma:cp-OclAsTypeBrakeComponent-BrakeCaliper-BrakeCaliper-0}{%
\setisabellecontext{Brake{\isacharunderscore}{\kern0pt}System}%
\isakeywordONE{lemma}\isamarkupfalse%
\ cp{\isacharunderscore}{\kern0pt}OclAsType\isactrlsub B\isactrlsub r\isactrlsub a\isactrlsub k\isactrlsub e\isactrlsub C\isactrlsub o\isactrlsub m\isactrlsub p\isactrlsub o\isactrlsub n\isactrlsub e\isactrlsub n\isactrlsub t{\isacharunderscore}{\kern0pt}BrakeCaliper{\isacharunderscore}{\kern0pt}BrakeCaliper{\isacharcolon}{\kern0pt}\isanewline}%
\SNIP{lemma:cp-OclAsTypeBrakeComponent-BrakeCaliper-BrakeCaliper-1}{%
\ \ {\isachardoublequoteopen}cp\ P\ {\isasymLongrightarrow}\ cp{\isacharparenleft}{\kern0pt}{\isasymlambda}X\ {\isachardot}{\kern0pt}\ {\isacharparenleft}{\kern0pt}P\ {\isacharparenleft}{\kern0pt}X\ {\isacharcolon}{\kern0pt}{\isacharcolon}{\kern0pt}BrakeCaliper{\isacharparenright}{\kern0pt}{\isacharcolon}{\kern0pt}{\isacharcolon}{\kern0pt}BrakeCaliper{\isacharparenright}{\kern0pt}\ {\isachardot}{\kern0pt}oclAsType{\isacharparenleft}{\kern0pt}BrakeComponent{\isacharparenright}{\kern0pt}{\isacharparenright}{\kern0pt}{\isachardoublequoteclose}\isadelimproof
\endisadelimproof
\isanewline}%
\SNIP{lemma:cp-OclAsTypeBrakeComponent-BrakeCaliper-BrakeCaliper-2}{%
\isadelimproof
\ \ \endisadelimproof
\isatagproof
\isakeywordONE{by}\isamarkupfalse%
{\isacharparenleft}{\kern0pt}rule\ cpI{\isadigit{1}}{\isacharcomma}{\kern0pt}\ simp{\isacharunderscore}{\kern0pt}all\ add{\isacharcolon}{\kern0pt}\ OclAsType\isactrlsub B\isactrlsub r\isactrlsub a\isactrlsub k\isactrlsub e\isactrlsub C\isactrlsub o\isactrlsub m\isactrlsub p\isactrlsub o\isactrlsub n\isactrlsub e\isactrlsub n\isactrlsub t{\isacharunderscore}{\kern0pt}BrakeCaliper{\isacharparenright}{\kern0pt}\endisatagproof
\isadelimproof
\endisadelimproof
}%
\SNIP{lemma:cp-OclAsTypeBrakeComponent-BrakeCaliper-BrakeComponent-0}{%
\setisabellecontext{Brake{\isacharunderscore}{\kern0pt}System}%
\isakeywordONE{lemma}\isamarkupfalse%
\ cp{\isacharunderscore}{\kern0pt}OclAsType\isactrlsub B\isactrlsub r\isactrlsub a\isactrlsub k\isactrlsub e\isactrlsub C\isactrlsub o\isactrlsub m\isactrlsub p\isactrlsub o\isactrlsub n\isactrlsub e\isactrlsub n\isactrlsub t{\isacharunderscore}{\kern0pt}BrakeCaliper{\isacharunderscore}{\kern0pt}BrakeComponent{\isacharcolon}{\kern0pt}\isanewline}%
\SNIP{lemma:cp-OclAsTypeBrakeComponent-BrakeCaliper-BrakeComponent-1}{%
\ \ {\isachardoublequoteopen}cp\ P\ {\isasymLongrightarrow}\ cp{\isacharparenleft}{\kern0pt}{\isasymlambda}X\ {\isachardot}{\kern0pt}\ {\isacharparenleft}{\kern0pt}P\ {\isacharparenleft}{\kern0pt}X\ {\isacharcolon}{\kern0pt}{\isacharcolon}{\kern0pt}BrakeCaliper{\isacharparenright}{\kern0pt}{\isacharcolon}{\kern0pt}{\isacharcolon}{\kern0pt}BrakeComponent{\isacharparenright}{\kern0pt}\ {\isachardot}{\kern0pt}oclAsType{\isacharparenleft}{\kern0pt}BrakeComponent{\isacharparenright}{\kern0pt}{\isacharparenright}{\kern0pt}{\isachardoublequoteclose}\isadelimproof
\endisadelimproof
\isanewline}%
\SNIP{lemma:cp-OclAsTypeBrakeComponent-BrakeCaliper-BrakeComponent-2}{%
\isadelimproof
\ \ \endisadelimproof
\isatagproof
\isakeywordONE{by}\isamarkupfalse%
{\isacharparenleft}{\kern0pt}rule\ cpI{\isadigit{1}}{\isacharcomma}{\kern0pt}\ simp{\isacharunderscore}{\kern0pt}all\ add{\isacharcolon}{\kern0pt}\ OclAsType\isactrlsub B\isactrlsub r\isactrlsub a\isactrlsub k\isactrlsub e\isactrlsub C\isactrlsub o\isactrlsub m\isactrlsub p\isactrlsub o\isactrlsub n\isactrlsub e\isactrlsub n\isactrlsub t{\isacharunderscore}{\kern0pt}BrakeComponent{\isacharparenright}{\kern0pt}\endisatagproof
\isadelimproof
\endisadelimproof
}%
\SNIP{lemma:cp-OclAsTypeBrakeComponent-BrakeComponent-BrakeCaliper-0}{%
\setisabellecontext{Brake{\isacharunderscore}{\kern0pt}System}%
\isakeywordONE{lemma}\isamarkupfalse%
\ cp{\isacharunderscore}{\kern0pt}OclAsType\isactrlsub B\isactrlsub r\isactrlsub a\isactrlsub k\isactrlsub e\isactrlsub C\isactrlsub o\isactrlsub m\isactrlsub p\isactrlsub o\isactrlsub n\isactrlsub e\isactrlsub n\isactrlsub t{\isacharunderscore}{\kern0pt}BrakeComponent{\isacharunderscore}{\kern0pt}BrakeCaliper{\isacharcolon}{\kern0pt}\isanewline}%
\SNIP{lemma:cp-OclAsTypeBrakeComponent-BrakeComponent-BrakeCaliper-1}{%
\ \ {\isachardoublequoteopen}cp\ P\ {\isasymLongrightarrow}\ cp{\isacharparenleft}{\kern0pt}{\isasymlambda}X\ {\isachardot}{\kern0pt}\ {\isacharparenleft}{\kern0pt}P\ {\isacharparenleft}{\kern0pt}X\ {\isacharcolon}{\kern0pt}{\isacharcolon}{\kern0pt}BrakeComponent{\isacharparenright}{\kern0pt}{\isacharcolon}{\kern0pt}{\isacharcolon}{\kern0pt}BrakeCaliper{\isacharparenright}{\kern0pt}\ {\isachardot}{\kern0pt}oclAsType{\isacharparenleft}{\kern0pt}BrakeComponent{\isacharparenright}{\kern0pt}{\isacharparenright}{\kern0pt}{\isachardoublequoteclose}\isadelimproof
\endisadelimproof
\isanewline}%
\SNIP{lemma:cp-OclAsTypeBrakeComponent-BrakeComponent-BrakeCaliper-2}{%
\isadelimproof
\ \ \endisadelimproof
\isatagproof
\isakeywordONE{by}\isamarkupfalse%
{\isacharparenleft}{\kern0pt}rule\ cpI{\isadigit{1}}{\isacharcomma}{\kern0pt}\ simp{\isacharunderscore}{\kern0pt}all\ add{\isacharcolon}{\kern0pt}\ OclAsType\isactrlsub B\isactrlsub r\isactrlsub a\isactrlsub k\isactrlsub e\isactrlsub C\isactrlsub o\isactrlsub m\isactrlsub p\isactrlsub o\isactrlsub n\isactrlsub e\isactrlsub n\isactrlsub t{\isacharunderscore}{\kern0pt}BrakeCaliper{\isacharparenright}{\kern0pt}\endisatagproof
\isadelimproof
\endisadelimproof
}%
\SNIP{lemma:cp-OclAsTypeBrakeCaliper-BrakeComponent-BrakeCaliper-0}{%
\setisabellecontext{Brake{\isacharunderscore}{\kern0pt}System}%
\isakeywordONE{lemma}\isamarkupfalse%
\ cp{\isacharunderscore}{\kern0pt}OclAsType\isactrlsub B\isactrlsub r\isactrlsub a\isactrlsub k\isactrlsub e\isactrlsub C\isactrlsub a\isactrlsub l\isactrlsub i\isactrlsub p\isactrlsub e\isactrlsub r{\isacharunderscore}{\kern0pt}BrakeComponent{\isacharunderscore}{\kern0pt}BrakeCaliper{\isacharcolon}{\kern0pt}\isanewline}%
\SNIP{lemma:cp-OclAsTypeBrakeCaliper-BrakeComponent-BrakeCaliper-1}{%
\ \ {\isachardoublequoteopen}cp\ P\ {\isasymLongrightarrow}\ cp{\isacharparenleft}{\kern0pt}{\isasymlambda}X\ {\isachardot}{\kern0pt}\ {\isacharparenleft}{\kern0pt}P\ {\isacharparenleft}{\kern0pt}X\ {\isacharcolon}{\kern0pt}{\isacharcolon}{\kern0pt}BrakeComponent{\isacharparenright}{\kern0pt}{\isacharcolon}{\kern0pt}{\isacharcolon}{\kern0pt}BrakeCaliper{\isacharparenright}{\kern0pt}\ {\isachardot}{\kern0pt}oclAsType{\isacharparenleft}{\kern0pt}BrakeCaliper{\isacharparenright}{\kern0pt}{\isacharparenright}{\kern0pt}{\isachardoublequoteclose}\isadelimproof
\endisadelimproof
\isanewline}%
\SNIP{lemma:cp-OclAsTypeBrakeCaliper-BrakeComponent-BrakeCaliper-2}{%
\isadelimproof
\ \ \endisadelimproof
\isatagproof
\isakeywordONE{by}\isamarkupfalse%
{\isacharparenleft}{\kern0pt}rule\ cpI{\isadigit{1}}{\isacharcomma}{\kern0pt}\ simp{\isacharunderscore}{\kern0pt}all\ add{\isacharcolon}{\kern0pt}\ OclAsType\isactrlsub B\isactrlsub r\isactrlsub a\isactrlsub k\isactrlsub e\isactrlsub C\isactrlsub a\isactrlsub l\isactrlsub i\isactrlsub p\isactrlsub e\isactrlsub r{\isacharunderscore}{\kern0pt}BrakeCaliper{\isacharparenright}{\kern0pt}\endisatagproof
\isadelimproof
\endisadelimproof
}%
\SNIP{lemma:cp-OclAsTypeBrakeComponent-BrakeHose-BrakeHose-0}{%
\setisabellecontext{Brake{\isacharunderscore}{\kern0pt}System}%
\isakeywordONE{lemma}\isamarkupfalse%
\ cp{\isacharunderscore}{\kern0pt}OclAsType\isactrlsub B\isactrlsub r\isactrlsub a\isactrlsub k\isactrlsub e\isactrlsub C\isactrlsub o\isactrlsub m\isactrlsub p\isactrlsub o\isactrlsub n\isactrlsub e\isactrlsub n\isactrlsub t{\isacharunderscore}{\kern0pt}BrakeHose{\isacharunderscore}{\kern0pt}BrakeHose{\isacharcolon}{\kern0pt}\isanewline}%
\SNIP{lemma:cp-OclAsTypeBrakeComponent-BrakeHose-BrakeHose-1}{%
\ \ {\isachardoublequoteopen}cp\ P\ {\isasymLongrightarrow}\ cp{\isacharparenleft}{\kern0pt}{\isasymlambda}X\ {\isachardot}{\kern0pt}\ {\isacharparenleft}{\kern0pt}P\ {\isacharparenleft}{\kern0pt}X\ {\isacharcolon}{\kern0pt}{\isacharcolon}{\kern0pt}BrakeHose{\isacharparenright}{\kern0pt}{\isacharcolon}{\kern0pt}{\isacharcolon}{\kern0pt}BrakeHose{\isacharparenright}{\kern0pt}\ {\isachardot}{\kern0pt}oclAsType{\isacharparenleft}{\kern0pt}BrakeComponent{\isacharparenright}{\kern0pt}{\isacharparenright}{\kern0pt}{\isachardoublequoteclose}\isadelimproof
\endisadelimproof
\isanewline}%
\SNIP{lemma:cp-OclAsTypeBrakeComponent-BrakeHose-BrakeHose-2}{%
\isadelimproof
\ \ \endisadelimproof
\isatagproof
\isakeywordONE{by}\isamarkupfalse%
{\isacharparenleft}{\kern0pt}rule\ cpI{\isadigit{1}}{\isacharcomma}{\kern0pt}\ simp{\isacharunderscore}{\kern0pt}all\ add{\isacharcolon}{\kern0pt}\ OclAsType\isactrlsub B\isactrlsub r\isactrlsub a\isactrlsub k\isactrlsub e\isactrlsub C\isactrlsub o\isactrlsub m\isactrlsub p\isactrlsub o\isactrlsub n\isactrlsub e\isactrlsub n\isactrlsub t{\isacharunderscore}{\kern0pt}BrakeHose{\isacharparenright}{\kern0pt}\endisatagproof
\isadelimproof
\endisadelimproof
}%
\SNIP{lemma:cp-OclAsTypeBrakeComponent-BrakeHose-BrakeComponent-0}{%
\setisabellecontext{Brake{\isacharunderscore}{\kern0pt}System}%
\isakeywordONE{lemma}\isamarkupfalse%
\ cp{\isacharunderscore}{\kern0pt}OclAsType\isactrlsub B\isactrlsub r\isactrlsub a\isactrlsub k\isactrlsub e\isactrlsub C\isactrlsub o\isactrlsub m\isactrlsub p\isactrlsub o\isactrlsub n\isactrlsub e\isactrlsub n\isactrlsub t{\isacharunderscore}{\kern0pt}BrakeHose{\isacharunderscore}{\kern0pt}BrakeComponent{\isacharcolon}{\kern0pt}\isanewline}%
\SNIP{lemma:cp-OclAsTypeBrakeComponent-BrakeHose-BrakeComponent-1}{%
\ \ {\isachardoublequoteopen}cp\ P\ {\isasymLongrightarrow}\ cp{\isacharparenleft}{\kern0pt}{\isasymlambda}X\ {\isachardot}{\kern0pt}\ {\isacharparenleft}{\kern0pt}P\ {\isacharparenleft}{\kern0pt}X\ {\isacharcolon}{\kern0pt}{\isacharcolon}{\kern0pt}BrakeHose{\isacharparenright}{\kern0pt}{\isacharcolon}{\kern0pt}{\isacharcolon}{\kern0pt}BrakeComponent{\isacharparenright}{\kern0pt}\ {\isachardot}{\kern0pt}oclAsType{\isacharparenleft}{\kern0pt}BrakeComponent{\isacharparenright}{\kern0pt}{\isacharparenright}{\kern0pt}{\isachardoublequoteclose}\isadelimproof
\endisadelimproof
\isanewline}%
\SNIP{lemma:cp-OclAsTypeBrakeComponent-BrakeHose-BrakeComponent-2}{%
\isadelimproof
\ \ \endisadelimproof
\isatagproof
\isakeywordONE{by}\isamarkupfalse%
{\isacharparenleft}{\kern0pt}rule\ cpI{\isadigit{1}}{\isacharcomma}{\kern0pt}\ simp{\isacharunderscore}{\kern0pt}all\ add{\isacharcolon}{\kern0pt}\ OclAsType\isactrlsub B\isactrlsub r\isactrlsub a\isactrlsub k\isactrlsub e\isactrlsub C\isactrlsub o\isactrlsub m\isactrlsub p\isactrlsub o\isactrlsub n\isactrlsub e\isactrlsub n\isactrlsub t{\isacharunderscore}{\kern0pt}BrakeComponent{\isacharparenright}{\kern0pt}\endisatagproof
\isadelimproof
\endisadelimproof
}%
\SNIP{lemma:cp-OclAsTypeBrakeComponent-BrakeComponent-BrakeHose-0}{%
\setisabellecontext{Brake{\isacharunderscore}{\kern0pt}System}%
\isakeywordONE{lemma}\isamarkupfalse%
\ cp{\isacharunderscore}{\kern0pt}OclAsType\isactrlsub B\isactrlsub r\isactrlsub a\isactrlsub k\isactrlsub e\isactrlsub C\isactrlsub o\isactrlsub m\isactrlsub p\isactrlsub o\isactrlsub n\isactrlsub e\isactrlsub n\isactrlsub t{\isacharunderscore}{\kern0pt}BrakeComponent{\isacharunderscore}{\kern0pt}BrakeHose{\isacharcolon}{\kern0pt}\isanewline}%
\SNIP{lemma:cp-OclAsTypeBrakeComponent-BrakeComponent-BrakeHose-1}{%
\ \ {\isachardoublequoteopen}cp\ P\ {\isasymLongrightarrow}\ cp{\isacharparenleft}{\kern0pt}{\isasymlambda}X\ {\isachardot}{\kern0pt}\ {\isacharparenleft}{\kern0pt}P\ {\isacharparenleft}{\kern0pt}X\ {\isacharcolon}{\kern0pt}{\isacharcolon}{\kern0pt}BrakeComponent{\isacharparenright}{\kern0pt}{\isacharcolon}{\kern0pt}{\isacharcolon}{\kern0pt}BrakeHose{\isacharparenright}{\kern0pt}\ {\isachardot}{\kern0pt}oclAsType{\isacharparenleft}{\kern0pt}BrakeComponent{\isacharparenright}{\kern0pt}{\isacharparenright}{\kern0pt}{\isachardoublequoteclose}\isadelimproof
\endisadelimproof
\isanewline}%
\SNIP{lemma:cp-OclAsTypeBrakeComponent-BrakeComponent-BrakeHose-2}{%
\isadelimproof
\ \ \endisadelimproof
\isatagproof
\isakeywordONE{by}\isamarkupfalse%
{\isacharparenleft}{\kern0pt}rule\ cpI{\isadigit{1}}{\isacharcomma}{\kern0pt}\ simp{\isacharunderscore}{\kern0pt}all\ add{\isacharcolon}{\kern0pt}\ OclAsType\isactrlsub B\isactrlsub r\isactrlsub a\isactrlsub k\isactrlsub e\isactrlsub C\isactrlsub o\isactrlsub m\isactrlsub p\isactrlsub o\isactrlsub n\isactrlsub e\isactrlsub n\isactrlsub t{\isacharunderscore}{\kern0pt}BrakeHose{\isacharparenright}{\kern0pt}\endisatagproof
\isadelimproof
\endisadelimproof
}%
\SNIP{lemma:cp-OclAsTypeBrakeHose-BrakeComponent-BrakeHose-0}{%
\setisabellecontext{Brake{\isacharunderscore}{\kern0pt}System}%
\isakeywordONE{lemma}\isamarkupfalse%
\ cp{\isacharunderscore}{\kern0pt}OclAsType\isactrlsub B\isactrlsub r\isactrlsub a\isactrlsub k\isactrlsub e\isactrlsub H\isactrlsub o\isactrlsub s\isactrlsub e{\isacharunderscore}{\kern0pt}BrakeComponent{\isacharunderscore}{\kern0pt}BrakeHose{\isacharcolon}{\kern0pt}\isanewline}%
\SNIP{lemma:cp-OclAsTypeBrakeHose-BrakeComponent-BrakeHose-1}{%
\ \ {\isachardoublequoteopen}cp\ P\ {\isasymLongrightarrow}\ cp{\isacharparenleft}{\kern0pt}{\isasymlambda}X\ {\isachardot}{\kern0pt}\ {\isacharparenleft}{\kern0pt}P\ {\isacharparenleft}{\kern0pt}X\ {\isacharcolon}{\kern0pt}{\isacharcolon}{\kern0pt}BrakeComponent{\isacharparenright}{\kern0pt}{\isacharcolon}{\kern0pt}{\isacharcolon}{\kern0pt}BrakeHose{\isacharparenright}{\kern0pt}\ {\isachardot}{\kern0pt}oclAsType{\isacharparenleft}{\kern0pt}BrakeHose{\isacharparenright}{\kern0pt}{\isacharparenright}{\kern0pt}{\isachardoublequoteclose}\isadelimproof
\endisadelimproof
\isanewline}%
\SNIP{lemma:cp-OclAsTypeBrakeHose-BrakeComponent-BrakeHose-2}{%
\isadelimproof
\ \ \endisadelimproof
\isatagproof
\isakeywordONE{by}\isamarkupfalse%
{\isacharparenleft}{\kern0pt}rule\ cpI{\isadigit{1}}{\isacharcomma}{\kern0pt}\ simp{\isacharunderscore}{\kern0pt}all\ add{\isacharcolon}{\kern0pt}\ OclAsType\isactrlsub B\isactrlsub r\isactrlsub a\isactrlsub k\isactrlsub e\isactrlsub H\isactrlsub o\isactrlsub s\isactrlsub e{\isacharunderscore}{\kern0pt}BrakeHose{\isacharparenright}{\kern0pt}\endisatagproof
\isadelimproof
\endisadelimproof
}%
\SNIP{lemma:cp-OclAsTypeBrakeComponent-BrakeDisk-BrakeDisk-0}{%
\setisabellecontext{Brake{\isacharunderscore}{\kern0pt}System}%
\isakeywordONE{lemma}\isamarkupfalse%
\ cp{\isacharunderscore}{\kern0pt}OclAsType\isactrlsub B\isactrlsub r\isactrlsub a\isactrlsub k\isactrlsub e\isactrlsub C\isactrlsub o\isactrlsub m\isactrlsub p\isactrlsub o\isactrlsub n\isactrlsub e\isactrlsub n\isactrlsub t{\isacharunderscore}{\kern0pt}BrakeDisk{\isacharunderscore}{\kern0pt}BrakeDisk{\isacharcolon}{\kern0pt}\isanewline}%
\SNIP{lemma:cp-OclAsTypeBrakeComponent-BrakeDisk-BrakeDisk-1}{%
\ \ {\isachardoublequoteopen}cp\ P\ {\isasymLongrightarrow}\ cp{\isacharparenleft}{\kern0pt}{\isasymlambda}X\ {\isachardot}{\kern0pt}\ {\isacharparenleft}{\kern0pt}P\ {\isacharparenleft}{\kern0pt}X\ {\isacharcolon}{\kern0pt}{\isacharcolon}{\kern0pt}BrakeDisk{\isacharparenright}{\kern0pt}{\isacharcolon}{\kern0pt}{\isacharcolon}{\kern0pt}BrakeDisk{\isacharparenright}{\kern0pt}\ {\isachardot}{\kern0pt}oclAsType{\isacharparenleft}{\kern0pt}BrakeComponent{\isacharparenright}{\kern0pt}{\isacharparenright}{\kern0pt}{\isachardoublequoteclose}\isadelimproof
\endisadelimproof
\isanewline}%
\SNIP{lemma:cp-OclAsTypeBrakeComponent-BrakeDisk-BrakeDisk-2}{%
\isadelimproof
\ \ \endisadelimproof
\isatagproof
\isakeywordONE{by}\isamarkupfalse%
{\isacharparenleft}{\kern0pt}rule\ cpI{\isadigit{1}}{\isacharcomma}{\kern0pt}\ simp{\isacharunderscore}{\kern0pt}all\ add{\isacharcolon}{\kern0pt}\ OclAsType\isactrlsub B\isactrlsub r\isactrlsub a\isactrlsub k\isactrlsub e\isactrlsub C\isactrlsub o\isactrlsub m\isactrlsub p\isactrlsub o\isactrlsub n\isactrlsub e\isactrlsub n\isactrlsub t{\isacharunderscore}{\kern0pt}BrakeDisk{\isacharparenright}{\kern0pt}\endisatagproof
\isadelimproof
\endisadelimproof
}%
\SNIP{lemma:cp-OclAsTypeBrakeComponent-BrakeDisk-BrakeComponent-0}{%
\setisabellecontext{Brake{\isacharunderscore}{\kern0pt}System}%
\isakeywordONE{lemma}\isamarkupfalse%
\ cp{\isacharunderscore}{\kern0pt}OclAsType\isactrlsub B\isactrlsub r\isactrlsub a\isactrlsub k\isactrlsub e\isactrlsub C\isactrlsub o\isactrlsub m\isactrlsub p\isactrlsub o\isactrlsub n\isactrlsub e\isactrlsub n\isactrlsub t{\isacharunderscore}{\kern0pt}BrakeDisk{\isacharunderscore}{\kern0pt}BrakeComponent{\isacharcolon}{\kern0pt}\isanewline}%
\SNIP{lemma:cp-OclAsTypeBrakeComponent-BrakeDisk-BrakeComponent-1}{%
\ \ {\isachardoublequoteopen}cp\ P\ {\isasymLongrightarrow}\ cp{\isacharparenleft}{\kern0pt}{\isasymlambda}X\ {\isachardot}{\kern0pt}\ {\isacharparenleft}{\kern0pt}P\ {\isacharparenleft}{\kern0pt}X\ {\isacharcolon}{\kern0pt}{\isacharcolon}{\kern0pt}BrakeDisk{\isacharparenright}{\kern0pt}{\isacharcolon}{\kern0pt}{\isacharcolon}{\kern0pt}BrakeComponent{\isacharparenright}{\kern0pt}\ {\isachardot}{\kern0pt}oclAsType{\isacharparenleft}{\kern0pt}BrakeComponent{\isacharparenright}{\kern0pt}{\isacharparenright}{\kern0pt}{\isachardoublequoteclose}\isadelimproof
\endisadelimproof
\isanewline}%
\SNIP{lemma:cp-OclAsTypeBrakeComponent-BrakeDisk-BrakeComponent-2}{%
\isadelimproof
\ \ \endisadelimproof
\isatagproof
\isakeywordONE{by}\isamarkupfalse%
{\isacharparenleft}{\kern0pt}rule\ cpI{\isadigit{1}}{\isacharcomma}{\kern0pt}\ simp{\isacharunderscore}{\kern0pt}all\ add{\isacharcolon}{\kern0pt}\ OclAsType\isactrlsub B\isactrlsub r\isactrlsub a\isactrlsub k\isactrlsub e\isactrlsub C\isactrlsub o\isactrlsub m\isactrlsub p\isactrlsub o\isactrlsub n\isactrlsub e\isactrlsub n\isactrlsub t{\isacharunderscore}{\kern0pt}BrakeComponent{\isacharparenright}{\kern0pt}\endisatagproof
\isadelimproof
\endisadelimproof
}%
\SNIP{lemma:cp-OclAsTypeBrakeComponent-BrakeComponent-BrakeDisk-0}{%
\setisabellecontext{Brake{\isacharunderscore}{\kern0pt}System}%
\isakeywordONE{lemma}\isamarkupfalse%
\ cp{\isacharunderscore}{\kern0pt}OclAsType\isactrlsub B\isactrlsub r\isactrlsub a\isactrlsub k\isactrlsub e\isactrlsub C\isactrlsub o\isactrlsub m\isactrlsub p\isactrlsub o\isactrlsub n\isactrlsub e\isactrlsub n\isactrlsub t{\isacharunderscore}{\kern0pt}BrakeComponent{\isacharunderscore}{\kern0pt}BrakeDisk{\isacharcolon}{\kern0pt}\isanewline}%
\SNIP{lemma:cp-OclAsTypeBrakeComponent-BrakeComponent-BrakeDisk-1}{%
\ \ {\isachardoublequoteopen}cp\ P\ {\isasymLongrightarrow}\ cp{\isacharparenleft}{\kern0pt}{\isasymlambda}X\ {\isachardot}{\kern0pt}\ {\isacharparenleft}{\kern0pt}P\ {\isacharparenleft}{\kern0pt}X\ {\isacharcolon}{\kern0pt}{\isacharcolon}{\kern0pt}BrakeComponent{\isacharparenright}{\kern0pt}{\isacharcolon}{\kern0pt}{\isacharcolon}{\kern0pt}BrakeDisk{\isacharparenright}{\kern0pt}\ {\isachardot}{\kern0pt}oclAsType{\isacharparenleft}{\kern0pt}BrakeComponent{\isacharparenright}{\kern0pt}{\isacharparenright}{\kern0pt}{\isachardoublequoteclose}\isadelimproof
\endisadelimproof
\isanewline}%
\SNIP{lemma:cp-OclAsTypeBrakeComponent-BrakeComponent-BrakeDisk-2}{%
\isadelimproof
\ \ \endisadelimproof
\isatagproof
\isakeywordONE{by}\isamarkupfalse%
{\isacharparenleft}{\kern0pt}rule\ cpI{\isadigit{1}}{\isacharcomma}{\kern0pt}\ simp{\isacharunderscore}{\kern0pt}all\ add{\isacharcolon}{\kern0pt}\ OclAsType\isactrlsub B\isactrlsub r\isactrlsub a\isactrlsub k\isactrlsub e\isactrlsub C\isactrlsub o\isactrlsub m\isactrlsub p\isactrlsub o\isactrlsub n\isactrlsub e\isactrlsub n\isactrlsub t{\isacharunderscore}{\kern0pt}BrakeDisk{\isacharparenright}{\kern0pt}\endisatagproof
\isadelimproof
\endisadelimproof
}%
\SNIP{lemma:cp-OclAsTypeBrakeDisk-BrakeComponent-BrakeDisk-0}{%
\setisabellecontext{Brake{\isacharunderscore}{\kern0pt}System}%
\isakeywordONE{lemma}\isamarkupfalse%
\ cp{\isacharunderscore}{\kern0pt}OclAsType\isactrlsub B\isactrlsub r\isactrlsub a\isactrlsub k\isactrlsub e\isactrlsub D\isactrlsub i\isactrlsub s\isactrlsub k{\isacharunderscore}{\kern0pt}BrakeComponent{\isacharunderscore}{\kern0pt}BrakeDisk{\isacharcolon}{\kern0pt}\isanewline}%
\SNIP{lemma:cp-OclAsTypeBrakeDisk-BrakeComponent-BrakeDisk-1}{%
\ \ {\isachardoublequoteopen}cp\ P\ {\isasymLongrightarrow}\ cp{\isacharparenleft}{\kern0pt}{\isasymlambda}X\ {\isachardot}{\kern0pt}\ {\isacharparenleft}{\kern0pt}P\ {\isacharparenleft}{\kern0pt}X\ {\isacharcolon}{\kern0pt}{\isacharcolon}{\kern0pt}BrakeComponent{\isacharparenright}{\kern0pt}{\isacharcolon}{\kern0pt}{\isacharcolon}{\kern0pt}BrakeDisk{\isacharparenright}{\kern0pt}\ {\isachardot}{\kern0pt}oclAsType{\isacharparenleft}{\kern0pt}BrakeDisk{\isacharparenright}{\kern0pt}{\isacharparenright}{\kern0pt}{\isachardoublequoteclose}\isadelimproof
\endisadelimproof
\isanewline}%
\SNIP{lemma:cp-OclAsTypeBrakeDisk-BrakeComponent-BrakeDisk-2}{%
\isadelimproof
\ \ \endisadelimproof
\isatagproof
\isakeywordONE{by}\isamarkupfalse%
{\isacharparenleft}{\kern0pt}rule\ cpI{\isadigit{1}}{\isacharcomma}{\kern0pt}\ simp{\isacharunderscore}{\kern0pt}all\ add{\isacharcolon}{\kern0pt}\ OclAsType\isactrlsub B\isactrlsub r\isactrlsub a\isactrlsub k\isactrlsub e\isactrlsub D\isactrlsub i\isactrlsub s\isactrlsub k{\isacharunderscore}{\kern0pt}BrakeDisk{\isacharparenright}{\kern0pt}\endisatagproof
\isadelimproof
\endisadelimproof
}%
\SNIP{lemma:cp-OclAsTypeBrakeComponent-BrakePad-BrakePad-0}{%
\setisabellecontext{Brake{\isacharunderscore}{\kern0pt}System}%
\isakeywordONE{lemma}\isamarkupfalse%
\ cp{\isacharunderscore}{\kern0pt}OclAsType\isactrlsub B\isactrlsub r\isactrlsub a\isactrlsub k\isactrlsub e\isactrlsub C\isactrlsub o\isactrlsub m\isactrlsub p\isactrlsub o\isactrlsub n\isactrlsub e\isactrlsub n\isactrlsub t{\isacharunderscore}{\kern0pt}BrakePad{\isacharunderscore}{\kern0pt}BrakePad{\isacharcolon}{\kern0pt}\isanewline}%
\SNIP{lemma:cp-OclAsTypeBrakeComponent-BrakePad-BrakePad-1}{%
\ \ {\isachardoublequoteopen}cp\ P\ {\isasymLongrightarrow}\ cp{\isacharparenleft}{\kern0pt}{\isasymlambda}X\ {\isachardot}{\kern0pt}\ {\isacharparenleft}{\kern0pt}P\ {\isacharparenleft}{\kern0pt}X\ {\isacharcolon}{\kern0pt}{\isacharcolon}{\kern0pt}BrakePad{\isacharparenright}{\kern0pt}{\isacharcolon}{\kern0pt}{\isacharcolon}{\kern0pt}BrakePad{\isacharparenright}{\kern0pt}\ {\isachardot}{\kern0pt}oclAsType{\isacharparenleft}{\kern0pt}BrakeComponent{\isacharparenright}{\kern0pt}{\isacharparenright}{\kern0pt}{\isachardoublequoteclose}\isadelimproof
\endisadelimproof
\isanewline}%
\SNIP{lemma:cp-OclAsTypeBrakeComponent-BrakePad-BrakePad-2}{%
\isadelimproof
\ \ \endisadelimproof
\isatagproof
\isakeywordONE{by}\isamarkupfalse%
{\isacharparenleft}{\kern0pt}rule\ cpI{\isadigit{1}}{\isacharcomma}{\kern0pt}\ simp{\isacharunderscore}{\kern0pt}all\ add{\isacharcolon}{\kern0pt}\ OclAsType\isactrlsub B\isactrlsub r\isactrlsub a\isactrlsub k\isactrlsub e\isactrlsub C\isactrlsub o\isactrlsub m\isactrlsub p\isactrlsub o\isactrlsub n\isactrlsub e\isactrlsub n\isactrlsub t{\isacharunderscore}{\kern0pt}BrakePad{\isacharparenright}{\kern0pt}\endisatagproof
\isadelimproof
\endisadelimproof
}%
\SNIP{lemma:cp-OclAsTypeBrakeComponent-BrakePad-BrakeComponent-0}{%
\setisabellecontext{Brake{\isacharunderscore}{\kern0pt}System}%
\isakeywordONE{lemma}\isamarkupfalse%
\ cp{\isacharunderscore}{\kern0pt}OclAsType\isactrlsub B\isactrlsub r\isactrlsub a\isactrlsub k\isactrlsub e\isactrlsub C\isactrlsub o\isactrlsub m\isactrlsub p\isactrlsub o\isactrlsub n\isactrlsub e\isactrlsub n\isactrlsub t{\isacharunderscore}{\kern0pt}BrakePad{\isacharunderscore}{\kern0pt}BrakeComponent{\isacharcolon}{\kern0pt}\isanewline}%
\SNIP{lemma:cp-OclAsTypeBrakeComponent-BrakePad-BrakeComponent-1}{%
\ \ {\isachardoublequoteopen}cp\ P\ {\isasymLongrightarrow}\ cp{\isacharparenleft}{\kern0pt}{\isasymlambda}X\ {\isachardot}{\kern0pt}\ {\isacharparenleft}{\kern0pt}P\ {\isacharparenleft}{\kern0pt}X\ {\isacharcolon}{\kern0pt}{\isacharcolon}{\kern0pt}BrakePad{\isacharparenright}{\kern0pt}{\isacharcolon}{\kern0pt}{\isacharcolon}{\kern0pt}BrakeComponent{\isacharparenright}{\kern0pt}\ {\isachardot}{\kern0pt}oclAsType{\isacharparenleft}{\kern0pt}BrakeComponent{\isacharparenright}{\kern0pt}{\isacharparenright}{\kern0pt}{\isachardoublequoteclose}\isadelimproof
\endisadelimproof
\isanewline}%
\SNIP{lemma:cp-OclAsTypeBrakeComponent-BrakePad-BrakeComponent-2}{%
\isadelimproof
\ \ \endisadelimproof
\isatagproof
\isakeywordONE{by}\isamarkupfalse%
{\isacharparenleft}{\kern0pt}rule\ cpI{\isadigit{1}}{\isacharcomma}{\kern0pt}\ simp{\isacharunderscore}{\kern0pt}all\ add{\isacharcolon}{\kern0pt}\ OclAsType\isactrlsub B\isactrlsub r\isactrlsub a\isactrlsub k\isactrlsub e\isactrlsub C\isactrlsub o\isactrlsub m\isactrlsub p\isactrlsub o\isactrlsub n\isactrlsub e\isactrlsub n\isactrlsub t{\isacharunderscore}{\kern0pt}BrakeComponent{\isacharparenright}{\kern0pt}\endisatagproof
\isadelimproof
\endisadelimproof
}%
\SNIP{lemma:cp-OclAsTypeBrakeComponent-BrakeComponent-BrakePad-0}{%
\setisabellecontext{Brake{\isacharunderscore}{\kern0pt}System}%
\isakeywordONE{lemma}\isamarkupfalse%
\ cp{\isacharunderscore}{\kern0pt}OclAsType\isactrlsub B\isactrlsub r\isactrlsub a\isactrlsub k\isactrlsub e\isactrlsub C\isactrlsub o\isactrlsub m\isactrlsub p\isactrlsub o\isactrlsub n\isactrlsub e\isactrlsub n\isactrlsub t{\isacharunderscore}{\kern0pt}BrakeComponent{\isacharunderscore}{\kern0pt}BrakePad{\isacharcolon}{\kern0pt}\isanewline}%
\SNIP{lemma:cp-OclAsTypeBrakeComponent-BrakeComponent-BrakePad-1}{%
\ \ {\isachardoublequoteopen}cp\ P\ {\isasymLongrightarrow}\ cp{\isacharparenleft}{\kern0pt}{\isasymlambda}X\ {\isachardot}{\kern0pt}\ {\isacharparenleft}{\kern0pt}P\ {\isacharparenleft}{\kern0pt}X\ {\isacharcolon}{\kern0pt}{\isacharcolon}{\kern0pt}BrakeComponent{\isacharparenright}{\kern0pt}{\isacharcolon}{\kern0pt}{\isacharcolon}{\kern0pt}BrakePad{\isacharparenright}{\kern0pt}\ {\isachardot}{\kern0pt}oclAsType{\isacharparenleft}{\kern0pt}BrakeComponent{\isacharparenright}{\kern0pt}{\isacharparenright}{\kern0pt}{\isachardoublequoteclose}\isadelimproof
\endisadelimproof
\isanewline}%
\SNIP{lemma:cp-OclAsTypeBrakeComponent-BrakeComponent-BrakePad-2}{%
\isadelimproof
\ \ \endisadelimproof
\isatagproof
\isakeywordONE{by}\isamarkupfalse%
{\isacharparenleft}{\kern0pt}rule\ cpI{\isadigit{1}}{\isacharcomma}{\kern0pt}\ simp{\isacharunderscore}{\kern0pt}all\ add{\isacharcolon}{\kern0pt}\ OclAsType\isactrlsub B\isactrlsub r\isactrlsub a\isactrlsub k\isactrlsub e\isactrlsub C\isactrlsub o\isactrlsub m\isactrlsub p\isactrlsub o\isactrlsub n\isactrlsub e\isactrlsub n\isactrlsub t{\isacharunderscore}{\kern0pt}BrakePad{\isacharparenright}{\kern0pt}\endisatagproof
\isadelimproof
\endisadelimproof
}%
\SNIP{lemma:cp-OclAsTypeBrakePad-BrakeComponent-BrakePad-0}{%
\setisabellecontext{Brake{\isacharunderscore}{\kern0pt}System}%
\isakeywordONE{lemma}\isamarkupfalse%
\ cp{\isacharunderscore}{\kern0pt}OclAsType\isactrlsub B\isactrlsub r\isactrlsub a\isactrlsub k\isactrlsub e\isactrlsub P\isactrlsub a\isactrlsub d{\isacharunderscore}{\kern0pt}BrakeComponent{\isacharunderscore}{\kern0pt}BrakePad{\isacharcolon}{\kern0pt}\isanewline}%
\SNIP{lemma:cp-OclAsTypeBrakePad-BrakeComponent-BrakePad-1}{%
\ \ {\isachardoublequoteopen}cp\ P\ {\isasymLongrightarrow}\ cp{\isacharparenleft}{\kern0pt}{\isasymlambda}X\ {\isachardot}{\kern0pt}\ {\isacharparenleft}{\kern0pt}P\ {\isacharparenleft}{\kern0pt}X\ {\isacharcolon}{\kern0pt}{\isacharcolon}{\kern0pt}BrakeComponent{\isacharparenright}{\kern0pt}{\isacharcolon}{\kern0pt}{\isacharcolon}{\kern0pt}BrakePad{\isacharparenright}{\kern0pt}\ {\isachardot}{\kern0pt}oclAsType{\isacharparenleft}{\kern0pt}BrakePad{\isacharparenright}{\kern0pt}{\isacharparenright}{\kern0pt}{\isachardoublequoteclose}\isadelimproof
\endisadelimproof
\isanewline}%
\SNIP{lemma:cp-OclAsTypeBrakePad-BrakeComponent-BrakePad-2}{%
\isadelimproof
\ \ \endisadelimproof
\isatagproof
\isakeywordONE{by}\isamarkupfalse%
{\isacharparenleft}{\kern0pt}rule\ cpI{\isadigit{1}}{\isacharcomma}{\kern0pt}\ simp{\isacharunderscore}{\kern0pt}all\ add{\isacharcolon}{\kern0pt}\ OclAsType\isactrlsub B\isactrlsub r\isactrlsub a\isactrlsub k\isactrlsub e\isactrlsub P\isactrlsub a\isactrlsub d{\isacharunderscore}{\kern0pt}BrakePad{\isacharparenright}{\kern0pt}\endisatagproof
\isadelimproof
\endisadelimproof
}%
\SNIP{lemma:cp-OclAsTypeParameter-NumericParameter-NumericParameter-0}{%
\setisabellecontext{Brake{\isacharunderscore}{\kern0pt}System}%
\isakeywordONE{lemma}\isamarkupfalse%
\ cp{\isacharunderscore}{\kern0pt}OclAsType\isactrlsub P\isactrlsub a\isactrlsub r\isactrlsub a\isactrlsub m\isactrlsub e\isactrlsub t\isactrlsub e\isactrlsub r{\isacharunderscore}{\kern0pt}NumericParameter{\isacharunderscore}{\kern0pt}NumericParameter{\isacharcolon}{\kern0pt}\isanewline}%
\SNIP{lemma:cp-OclAsTypeParameter-NumericParameter-NumericParameter-1}{%
\ \ {\isachardoublequoteopen}cp\ P\ {\isasymLongrightarrow}\ cp{\isacharparenleft}{\kern0pt}{\isasymlambda}X\ {\isachardot}{\kern0pt}\ {\isacharparenleft}{\kern0pt}P\ {\isacharparenleft}{\kern0pt}X\ {\isacharcolon}{\kern0pt}{\isacharcolon}{\kern0pt}NumericParameter{\isacharparenright}{\kern0pt}{\isacharcolon}{\kern0pt}{\isacharcolon}{\kern0pt}NumericParameter{\isacharparenright}{\kern0pt}\ {\isachardot}{\kern0pt}oclAsType{\isacharparenleft}{\kern0pt}Parameter{\isacharparenright}{\kern0pt}{\isacharparenright}{\kern0pt}{\isachardoublequoteclose}\isadelimproof
\endisadelimproof
\isanewline}%
\SNIP{lemma:cp-OclAsTypeParameter-NumericParameter-NumericParameter-2}{%
\isadelimproof
\ \ \endisadelimproof
\isatagproof
\isakeywordONE{by}\isamarkupfalse%
{\isacharparenleft}{\kern0pt}rule\ cpI{\isadigit{1}}{\isacharcomma}{\kern0pt}\ simp{\isacharunderscore}{\kern0pt}all\ add{\isacharcolon}{\kern0pt}\ OclAsType\isactrlsub P\isactrlsub a\isactrlsub r\isactrlsub a\isactrlsub m\isactrlsub e\isactrlsub t\isactrlsub e\isactrlsub r{\isacharunderscore}{\kern0pt}NumericParameter{\isacharparenright}{\kern0pt}\endisatagproof
\isadelimproof
\endisadelimproof
}%
\SNIP{lemma:cp-OclAsTypeParameter-NumericParameter-Parameter-0}{%
\setisabellecontext{Brake{\isacharunderscore}{\kern0pt}System}%
\isakeywordONE{lemma}\isamarkupfalse%
\ cp{\isacharunderscore}{\kern0pt}OclAsType\isactrlsub P\isactrlsub a\isactrlsub r\isactrlsub a\isactrlsub m\isactrlsub e\isactrlsub t\isactrlsub e\isactrlsub r{\isacharunderscore}{\kern0pt}NumericParameter{\isacharunderscore}{\kern0pt}Parameter{\isacharcolon}{\kern0pt}\isanewline}%
\SNIP{lemma:cp-OclAsTypeParameter-NumericParameter-Parameter-1}{%
\ \ {\isachardoublequoteopen}cp\ P\ {\isasymLongrightarrow}\ cp{\isacharparenleft}{\kern0pt}{\isasymlambda}X\ {\isachardot}{\kern0pt}\ {\isacharparenleft}{\kern0pt}P\ {\isacharparenleft}{\kern0pt}X\ {\isacharcolon}{\kern0pt}{\isacharcolon}{\kern0pt}NumericParameter{\isacharparenright}{\kern0pt}{\isacharcolon}{\kern0pt}{\isacharcolon}{\kern0pt}Parameter{\isacharparenright}{\kern0pt}\ {\isachardot}{\kern0pt}oclAsType{\isacharparenleft}{\kern0pt}Parameter{\isacharparenright}{\kern0pt}{\isacharparenright}{\kern0pt}{\isachardoublequoteclose}\isadelimproof
\endisadelimproof
\isanewline}%
\SNIP{lemma:cp-OclAsTypeParameter-NumericParameter-Parameter-2}{%
\isadelimproof
\ \ \endisadelimproof
\isatagproof
\isakeywordONE{by}\isamarkupfalse%
{\isacharparenleft}{\kern0pt}rule\ cpI{\isadigit{1}}{\isacharcomma}{\kern0pt}\ simp{\isacharunderscore}{\kern0pt}all\ add{\isacharcolon}{\kern0pt}\ OclAsType\isactrlsub P\isactrlsub a\isactrlsub r\isactrlsub a\isactrlsub m\isactrlsub e\isactrlsub t\isactrlsub e\isactrlsub r{\isacharunderscore}{\kern0pt}Parameter{\isacharparenright}{\kern0pt}\endisatagproof
\isadelimproof
\endisadelimproof
}%
\SNIP{lemma:cp-OclAsTypeParameter-Parameter-NumericParameter-0}{%
\setisabellecontext{Brake{\isacharunderscore}{\kern0pt}System}%
\isakeywordONE{lemma}\isamarkupfalse%
\ cp{\isacharunderscore}{\kern0pt}OclAsType\isactrlsub P\isactrlsub a\isactrlsub r\isactrlsub a\isactrlsub m\isactrlsub e\isactrlsub t\isactrlsub e\isactrlsub r{\isacharunderscore}{\kern0pt}Parameter{\isacharunderscore}{\kern0pt}NumericParameter{\isacharcolon}{\kern0pt}\isanewline}%
\SNIP{lemma:cp-OclAsTypeParameter-Parameter-NumericParameter-1}{%
\ \ {\isachardoublequoteopen}cp\ P\ {\isasymLongrightarrow}\ cp{\isacharparenleft}{\kern0pt}{\isasymlambda}X\ {\isachardot}{\kern0pt}\ {\isacharparenleft}{\kern0pt}P\ {\isacharparenleft}{\kern0pt}X\ {\isacharcolon}{\kern0pt}{\isacharcolon}{\kern0pt}Parameter{\isacharparenright}{\kern0pt}{\isacharcolon}{\kern0pt}{\isacharcolon}{\kern0pt}NumericParameter{\isacharparenright}{\kern0pt}\ {\isachardot}{\kern0pt}oclAsType{\isacharparenleft}{\kern0pt}Parameter{\isacharparenright}{\kern0pt}{\isacharparenright}{\kern0pt}{\isachardoublequoteclose}\isadelimproof
\endisadelimproof
\isanewline}%
\SNIP{lemma:cp-OclAsTypeParameter-Parameter-NumericParameter-2}{%
\isadelimproof
\ \ \endisadelimproof
\isatagproof
\isakeywordONE{by}\isamarkupfalse%
{\isacharparenleft}{\kern0pt}rule\ cpI{\isadigit{1}}{\isacharcomma}{\kern0pt}\ simp{\isacharunderscore}{\kern0pt}all\ add{\isacharcolon}{\kern0pt}\ OclAsType\isactrlsub P\isactrlsub a\isactrlsub r\isactrlsub a\isactrlsub m\isactrlsub e\isactrlsub t\isactrlsub e\isactrlsub r{\isacharunderscore}{\kern0pt}NumericParameter{\isacharparenright}{\kern0pt}\endisatagproof
\isadelimproof
\endisadelimproof
}%
\SNIP{lemma:cp-OclAsTypeNumericParameter-Parameter-NumericParameter-0}{%
\setisabellecontext{Brake{\isacharunderscore}{\kern0pt}System}%
\isakeywordONE{lemma}\isamarkupfalse%
\ cp{\isacharunderscore}{\kern0pt}OclAsType\isactrlsub N\isactrlsub u\isactrlsub m\isactrlsub e\isactrlsub r\isactrlsub i\isactrlsub c\isactrlsub P\isactrlsub a\isactrlsub r\isactrlsub a\isactrlsub m\isactrlsub e\isactrlsub t\isactrlsub e\isactrlsub r{\isacharunderscore}{\kern0pt}Parameter{\isacharunderscore}{\kern0pt}NumericParameter{\isacharcolon}{\kern0pt}\isanewline}%
\SNIP{lemma:cp-OclAsTypeNumericParameter-Parameter-NumericParameter-1}{%
\ \ {\isachardoublequoteopen}cp\ P\ {\isasymLongrightarrow}\ cp{\isacharparenleft}{\kern0pt}{\isasymlambda}X\ {\isachardot}{\kern0pt}\ {\isacharparenleft}{\kern0pt}P\ {\isacharparenleft}{\kern0pt}X\ {\isacharcolon}{\kern0pt}{\isacharcolon}{\kern0pt}Parameter{\isacharparenright}{\kern0pt}{\isacharcolon}{\kern0pt}{\isacharcolon}{\kern0pt}NumericParameter{\isacharparenright}{\kern0pt}\ {\isachardot}{\kern0pt}oclAsType{\isacharparenleft}{\kern0pt}NumericParameter{\isacharparenright}{\kern0pt}{\isacharparenright}{\kern0pt}{\isachardoublequoteclose}\isadelimproof
\endisadelimproof
\isanewline}%
\SNIP{lemma:cp-OclAsTypeNumericParameter-Parameter-NumericParameter-2}{%
\isadelimproof
\ \ \endisadelimproof
\isatagproof
\isakeywordONE{by}\isamarkupfalse%
{\isacharparenleft}{\kern0pt}rule\ cpI{\isadigit{1}}{\isacharcomma}{\kern0pt}\ simp{\isacharunderscore}{\kern0pt}all\ add{\isacharcolon}{\kern0pt}\ OclAsType\isactrlsub N\isactrlsub u\isactrlsub m\isactrlsub e\isactrlsub r\isactrlsub i\isactrlsub c\isactrlsub P\isactrlsub a\isactrlsub r\isactrlsub a\isactrlsub m\isactrlsub e\isactrlsub t\isactrlsub e\isactrlsub r{\isacharunderscore}{\kern0pt}NumericParameter{\isacharparenright}{\kern0pt}\endisatagproof
\isadelimproof
\endisadelimproof
}%
\SNIP{lemma:cp-OclAsTypeParameter-StringParameter-StringParameter-0}{%
\setisabellecontext{Brake{\isacharunderscore}{\kern0pt}System}%
\isakeywordONE{lemma}\isamarkupfalse%
\ cp{\isacharunderscore}{\kern0pt}OclAsType\isactrlsub P\isactrlsub a\isactrlsub r\isactrlsub a\isactrlsub m\isactrlsub e\isactrlsub t\isactrlsub e\isactrlsub r{\isacharunderscore}{\kern0pt}StringParameter{\isacharunderscore}{\kern0pt}StringParameter{\isacharcolon}{\kern0pt}\isanewline}%
\SNIP{lemma:cp-OclAsTypeParameter-StringParameter-StringParameter-1}{%
\ \ {\isachardoublequoteopen}cp\ P\ {\isasymLongrightarrow}\ cp{\isacharparenleft}{\kern0pt}{\isasymlambda}X\ {\isachardot}{\kern0pt}\ {\isacharparenleft}{\kern0pt}P\ {\isacharparenleft}{\kern0pt}X\ {\isacharcolon}{\kern0pt}{\isacharcolon}{\kern0pt}StringParameter{\isacharparenright}{\kern0pt}{\isacharcolon}{\kern0pt}{\isacharcolon}{\kern0pt}StringParameter{\isacharparenright}{\kern0pt}\ {\isachardot}{\kern0pt}oclAsType{\isacharparenleft}{\kern0pt}Parameter{\isacharparenright}{\kern0pt}{\isacharparenright}{\kern0pt}{\isachardoublequoteclose}\isadelimproof
\endisadelimproof
\isanewline}%
\SNIP{lemma:cp-OclAsTypeParameter-StringParameter-StringParameter-2}{%
\isadelimproof
\ \ \endisadelimproof
\isatagproof
\isakeywordONE{by}\isamarkupfalse%
{\isacharparenleft}{\kern0pt}rule\ cpI{\isadigit{1}}{\isacharcomma}{\kern0pt}\ simp{\isacharunderscore}{\kern0pt}all\ add{\isacharcolon}{\kern0pt}\ OclAsType\isactrlsub P\isactrlsub a\isactrlsub r\isactrlsub a\isactrlsub m\isactrlsub e\isactrlsub t\isactrlsub e\isactrlsub r{\isacharunderscore}{\kern0pt}StringParameter{\isacharparenright}{\kern0pt}\endisatagproof
\isadelimproof
\endisadelimproof
}%
\SNIP{lemma:cp-OclAsTypeParameter-StringParameter-Parameter-0}{%
\setisabellecontext{Brake{\isacharunderscore}{\kern0pt}System}%
\isakeywordONE{lemma}\isamarkupfalse%
\ cp{\isacharunderscore}{\kern0pt}OclAsType\isactrlsub P\isactrlsub a\isactrlsub r\isactrlsub a\isactrlsub m\isactrlsub e\isactrlsub t\isactrlsub e\isactrlsub r{\isacharunderscore}{\kern0pt}StringParameter{\isacharunderscore}{\kern0pt}Parameter{\isacharcolon}{\kern0pt}\isanewline}%
\SNIP{lemma:cp-OclAsTypeParameter-StringParameter-Parameter-1}{%
\ \ {\isachardoublequoteopen}cp\ P\ {\isasymLongrightarrow}\ cp{\isacharparenleft}{\kern0pt}{\isasymlambda}X\ {\isachardot}{\kern0pt}\ {\isacharparenleft}{\kern0pt}P\ {\isacharparenleft}{\kern0pt}X\ {\isacharcolon}{\kern0pt}{\isacharcolon}{\kern0pt}StringParameter{\isacharparenright}{\kern0pt}{\isacharcolon}{\kern0pt}{\isacharcolon}{\kern0pt}Parameter{\isacharparenright}{\kern0pt}\ {\isachardot}{\kern0pt}oclAsType{\isacharparenleft}{\kern0pt}Parameter{\isacharparenright}{\kern0pt}{\isacharparenright}{\kern0pt}{\isachardoublequoteclose}\isadelimproof
\endisadelimproof
\isanewline}%
\SNIP{lemma:cp-OclAsTypeParameter-StringParameter-Parameter-2}{%
\isadelimproof
\ \ \endisadelimproof
\isatagproof
\isakeywordONE{by}\isamarkupfalse%
{\isacharparenleft}{\kern0pt}rule\ cpI{\isadigit{1}}{\isacharcomma}{\kern0pt}\ simp{\isacharunderscore}{\kern0pt}all\ add{\isacharcolon}{\kern0pt}\ OclAsType\isactrlsub P\isactrlsub a\isactrlsub r\isactrlsub a\isactrlsub m\isactrlsub e\isactrlsub t\isactrlsub e\isactrlsub r{\isacharunderscore}{\kern0pt}Parameter{\isacharparenright}{\kern0pt}\endisatagproof
\isadelimproof
\endisadelimproof
}%
\SNIP{lemma:cp-OclAsTypeParameter-Parameter-StringParameter-0}{%
\setisabellecontext{Brake{\isacharunderscore}{\kern0pt}System}%
\isakeywordONE{lemma}\isamarkupfalse%
\ cp{\isacharunderscore}{\kern0pt}OclAsType\isactrlsub P\isactrlsub a\isactrlsub r\isactrlsub a\isactrlsub m\isactrlsub e\isactrlsub t\isactrlsub e\isactrlsub r{\isacharunderscore}{\kern0pt}Parameter{\isacharunderscore}{\kern0pt}StringParameter{\isacharcolon}{\kern0pt}\isanewline}%
\SNIP{lemma:cp-OclAsTypeParameter-Parameter-StringParameter-1}{%
\ \ {\isachardoublequoteopen}cp\ P\ {\isasymLongrightarrow}\ cp{\isacharparenleft}{\kern0pt}{\isasymlambda}X\ {\isachardot}{\kern0pt}\ {\isacharparenleft}{\kern0pt}P\ {\isacharparenleft}{\kern0pt}X\ {\isacharcolon}{\kern0pt}{\isacharcolon}{\kern0pt}Parameter{\isacharparenright}{\kern0pt}{\isacharcolon}{\kern0pt}{\isacharcolon}{\kern0pt}StringParameter{\isacharparenright}{\kern0pt}\ {\isachardot}{\kern0pt}oclAsType{\isacharparenleft}{\kern0pt}Parameter{\isacharparenright}{\kern0pt}{\isacharparenright}{\kern0pt}{\isachardoublequoteclose}\isadelimproof
\endisadelimproof
\isanewline}%
\SNIP{lemma:cp-OclAsTypeParameter-Parameter-StringParameter-2}{%
\isadelimproof
\ \ \endisadelimproof
\isatagproof
\isakeywordONE{by}\isamarkupfalse%
{\isacharparenleft}{\kern0pt}rule\ cpI{\isadigit{1}}{\isacharcomma}{\kern0pt}\ simp{\isacharunderscore}{\kern0pt}all\ add{\isacharcolon}{\kern0pt}\ OclAsType\isactrlsub P\isactrlsub a\isactrlsub r\isactrlsub a\isactrlsub m\isactrlsub e\isactrlsub t\isactrlsub e\isactrlsub r{\isacharunderscore}{\kern0pt}StringParameter{\isacharparenright}{\kern0pt}\endisatagproof
\isadelimproof
\endisadelimproof
}%
\SNIP{lemma:cp-OclAsTypeStringParameter-Parameter-StringParameter-0}{%
\setisabellecontext{Brake{\isacharunderscore}{\kern0pt}System}%
\isakeywordONE{lemma}\isamarkupfalse%
\ cp{\isacharunderscore}{\kern0pt}OclAsType\isactrlsub S\isactrlsub t\isactrlsub r\isactrlsub i\isactrlsub n\isactrlsub g\isactrlsub P\isactrlsub a\isactrlsub r\isactrlsub a\isactrlsub m\isactrlsub e\isactrlsub t\isactrlsub e\isactrlsub r{\isacharunderscore}{\kern0pt}Parameter{\isacharunderscore}{\kern0pt}StringParameter{\isacharcolon}{\kern0pt}\isanewline}%
\SNIP{lemma:cp-OclAsTypeStringParameter-Parameter-StringParameter-1}{%
\ \ {\isachardoublequoteopen}cp\ P\ {\isasymLongrightarrow}\ cp{\isacharparenleft}{\kern0pt}{\isasymlambda}X\ {\isachardot}{\kern0pt}\ {\isacharparenleft}{\kern0pt}P\ {\isacharparenleft}{\kern0pt}X\ {\isacharcolon}{\kern0pt}{\isacharcolon}{\kern0pt}Parameter{\isacharparenright}{\kern0pt}{\isacharcolon}{\kern0pt}{\isacharcolon}{\kern0pt}StringParameter{\isacharparenright}{\kern0pt}\ {\isachardot}{\kern0pt}oclAsType{\isacharparenleft}{\kern0pt}StringParameter{\isacharparenright}{\kern0pt}{\isacharparenright}{\kern0pt}{\isachardoublequoteclose}\isadelimproof
\endisadelimproof
\isanewline}%
\SNIP{lemma:cp-OclAsTypeStringParameter-Parameter-StringParameter-2}{%
\isadelimproof
\ \ \endisadelimproof
\isatagproof
\isakeywordONE{by}\isamarkupfalse%
{\isacharparenleft}{\kern0pt}rule\ cpI{\isadigit{1}}{\isacharcomma}{\kern0pt}\ simp{\isacharunderscore}{\kern0pt}all\ add{\isacharcolon}{\kern0pt}\ OclAsType\isactrlsub S\isactrlsub t\isactrlsub r\isactrlsub i\isactrlsub n\isactrlsub g\isactrlsub P\isactrlsub a\isactrlsub r\isactrlsub a\isactrlsub m\isactrlsub e\isactrlsub t\isactrlsub e\isactrlsub r{\isacharunderscore}{\kern0pt}StringParameter{\isacharparenright}{\kern0pt}\endisatagproof
\isadelimproof
\endisadelimproof
}%
\SNIP{lemma:cp-OclAsTypeParameter-BooleanParameter-BooleanParameter-0}{%
\setisabellecontext{Brake{\isacharunderscore}{\kern0pt}System}%
\isakeywordONE{lemma}\isamarkupfalse%
\ cp{\isacharunderscore}{\kern0pt}OclAsType\isactrlsub P\isactrlsub a\isactrlsub r\isactrlsub a\isactrlsub m\isactrlsub e\isactrlsub t\isactrlsub e\isactrlsub r{\isacharunderscore}{\kern0pt}BooleanParameter{\isacharunderscore}{\kern0pt}BooleanParameter{\isacharcolon}{\kern0pt}\isanewline}%
\SNIP{lemma:cp-OclAsTypeParameter-BooleanParameter-BooleanParameter-1}{%
\ \ {\isachardoublequoteopen}cp\ P\ {\isasymLongrightarrow}\ cp{\isacharparenleft}{\kern0pt}{\isasymlambda}X\ {\isachardot}{\kern0pt}\ {\isacharparenleft}{\kern0pt}P\ {\isacharparenleft}{\kern0pt}X\ {\isacharcolon}{\kern0pt}{\isacharcolon}{\kern0pt}BooleanParameter{\isacharparenright}{\kern0pt}{\isacharcolon}{\kern0pt}{\isacharcolon}{\kern0pt}BooleanParameter{\isacharparenright}{\kern0pt}\ {\isachardot}{\kern0pt}oclAsType{\isacharparenleft}{\kern0pt}Parameter{\isacharparenright}{\kern0pt}{\isacharparenright}{\kern0pt}{\isachardoublequoteclose}\isadelimproof
\endisadelimproof
\isanewline}%
\SNIP{lemma:cp-OclAsTypeParameter-BooleanParameter-BooleanParameter-2}{%
\isadelimproof
\ \ \endisadelimproof
\isatagproof
\isakeywordONE{by}\isamarkupfalse%
{\isacharparenleft}{\kern0pt}rule\ cpI{\isadigit{1}}{\isacharcomma}{\kern0pt}\ simp{\isacharunderscore}{\kern0pt}all\ add{\isacharcolon}{\kern0pt}\ OclAsType\isactrlsub P\isactrlsub a\isactrlsub r\isactrlsub a\isactrlsub m\isactrlsub e\isactrlsub t\isactrlsub e\isactrlsub r{\isacharunderscore}{\kern0pt}BooleanParameter{\isacharparenright}{\kern0pt}\endisatagproof
\isadelimproof
\endisadelimproof
}%
\SNIP{lemma:cp-OclAsTypeParameter-BooleanParameter-Parameter-0}{%
\setisabellecontext{Brake{\isacharunderscore}{\kern0pt}System}%
\isakeywordONE{lemma}\isamarkupfalse%
\ cp{\isacharunderscore}{\kern0pt}OclAsType\isactrlsub P\isactrlsub a\isactrlsub r\isactrlsub a\isactrlsub m\isactrlsub e\isactrlsub t\isactrlsub e\isactrlsub r{\isacharunderscore}{\kern0pt}BooleanParameter{\isacharunderscore}{\kern0pt}Parameter{\isacharcolon}{\kern0pt}\isanewline}%
\SNIP{lemma:cp-OclAsTypeParameter-BooleanParameter-Parameter-1}{%
\ \ {\isachardoublequoteopen}cp\ P\ {\isasymLongrightarrow}\ cp{\isacharparenleft}{\kern0pt}{\isasymlambda}X\ {\isachardot}{\kern0pt}\ {\isacharparenleft}{\kern0pt}P\ {\isacharparenleft}{\kern0pt}X\ {\isacharcolon}{\kern0pt}{\isacharcolon}{\kern0pt}BooleanParameter{\isacharparenright}{\kern0pt}{\isacharcolon}{\kern0pt}{\isacharcolon}{\kern0pt}Parameter{\isacharparenright}{\kern0pt}\ {\isachardot}{\kern0pt}oclAsType{\isacharparenleft}{\kern0pt}Parameter{\isacharparenright}{\kern0pt}{\isacharparenright}{\kern0pt}{\isachardoublequoteclose}\isadelimproof
\endisadelimproof
\isanewline}%
\SNIP{lemma:cp-OclAsTypeParameter-BooleanParameter-Parameter-2}{%
\isadelimproof
\ \ \endisadelimproof
\isatagproof
\isakeywordONE{by}\isamarkupfalse%
{\isacharparenleft}{\kern0pt}rule\ cpI{\isadigit{1}}{\isacharcomma}{\kern0pt}\ simp{\isacharunderscore}{\kern0pt}all\ add{\isacharcolon}{\kern0pt}\ OclAsType\isactrlsub P\isactrlsub a\isactrlsub r\isactrlsub a\isactrlsub m\isactrlsub e\isactrlsub t\isactrlsub e\isactrlsub r{\isacharunderscore}{\kern0pt}Parameter{\isacharparenright}{\kern0pt}\endisatagproof
\isadelimproof
\endisadelimproof
}%
\SNIP{lemma:cp-OclAsTypeParameter-Parameter-BooleanParameter-0}{%
\setisabellecontext{Brake{\isacharunderscore}{\kern0pt}System}%
\isakeywordONE{lemma}\isamarkupfalse%
\ cp{\isacharunderscore}{\kern0pt}OclAsType\isactrlsub P\isactrlsub a\isactrlsub r\isactrlsub a\isactrlsub m\isactrlsub e\isactrlsub t\isactrlsub e\isactrlsub r{\isacharunderscore}{\kern0pt}Parameter{\isacharunderscore}{\kern0pt}BooleanParameter{\isacharcolon}{\kern0pt}\isanewline}%
\SNIP{lemma:cp-OclAsTypeParameter-Parameter-BooleanParameter-1}{%
\ \ {\isachardoublequoteopen}cp\ P\ {\isasymLongrightarrow}\ cp{\isacharparenleft}{\kern0pt}{\isasymlambda}X\ {\isachardot}{\kern0pt}\ {\isacharparenleft}{\kern0pt}P\ {\isacharparenleft}{\kern0pt}X\ {\isacharcolon}{\kern0pt}{\isacharcolon}{\kern0pt}Parameter{\isacharparenright}{\kern0pt}{\isacharcolon}{\kern0pt}{\isacharcolon}{\kern0pt}BooleanParameter{\isacharparenright}{\kern0pt}\ {\isachardot}{\kern0pt}oclAsType{\isacharparenleft}{\kern0pt}Parameter{\isacharparenright}{\kern0pt}{\isacharparenright}{\kern0pt}{\isachardoublequoteclose}\isadelimproof
\endisadelimproof
\isanewline}%
\SNIP{lemma:cp-OclAsTypeParameter-Parameter-BooleanParameter-2}{%
\isadelimproof
\ \ \endisadelimproof
\isatagproof
\isakeywordONE{by}\isamarkupfalse%
{\isacharparenleft}{\kern0pt}rule\ cpI{\isadigit{1}}{\isacharcomma}{\kern0pt}\ simp{\isacharunderscore}{\kern0pt}all\ add{\isacharcolon}{\kern0pt}\ OclAsType\isactrlsub P\isactrlsub a\isactrlsub r\isactrlsub a\isactrlsub m\isactrlsub e\isactrlsub t\isactrlsub e\isactrlsub r{\isacharunderscore}{\kern0pt}BooleanParameter{\isacharparenright}{\kern0pt}\endisatagproof
\isadelimproof
\endisadelimproof
}%
\SNIP{lemma:cp-OclAsTypeBooleanParameter-Parameter-BooleanParameter-0}{%
\setisabellecontext{Brake{\isacharunderscore}{\kern0pt}System}%
\isakeywordONE{lemma}\isamarkupfalse%
\ cp{\isacharunderscore}{\kern0pt}OclAsType\isactrlsub B\isactrlsub o\isactrlsub o\isactrlsub l\isactrlsub e\isactrlsub a\isactrlsub n\isactrlsub P\isactrlsub a\isactrlsub r\isactrlsub a\isactrlsub m\isactrlsub e\isactrlsub t\isactrlsub e\isactrlsub r{\isacharunderscore}{\kern0pt}Parameter{\isacharunderscore}{\kern0pt}BooleanParameter{\isacharcolon}{\kern0pt}\isanewline}%
\SNIP{lemma:cp-OclAsTypeBooleanParameter-Parameter-BooleanParameter-1}{%
\ \ {\isachardoublequoteopen}cp\ P\ {\isasymLongrightarrow}\ cp{\isacharparenleft}{\kern0pt}{\isasymlambda}X\ {\isachardot}{\kern0pt}\ {\isacharparenleft}{\kern0pt}P\ {\isacharparenleft}{\kern0pt}X\ {\isacharcolon}{\kern0pt}{\isacharcolon}{\kern0pt}Parameter{\isacharparenright}{\kern0pt}{\isacharcolon}{\kern0pt}{\isacharcolon}{\kern0pt}BooleanParameter{\isacharparenright}{\kern0pt}\ {\isachardot}{\kern0pt}oclAsType{\isacharparenleft}{\kern0pt}BooleanParameter{\isacharparenright}{\kern0pt}{\isacharparenright}{\kern0pt}{\isachardoublequoteclose}\isadelimproof
\endisadelimproof
\isanewline}%
\SNIP{lemma:cp-OclAsTypeBooleanParameter-Parameter-BooleanParameter-2}{%
\isadelimproof
\ \ \endisadelimproof
\isatagproof
\isakeywordONE{by}\isamarkupfalse%
{\isacharparenleft}{\kern0pt}rule\ cpI{\isadigit{1}}{\isacharcomma}{\kern0pt}\ simp{\isacharunderscore}{\kern0pt}all\ add{\isacharcolon}{\kern0pt}\ OclAsType\isactrlsub B\isactrlsub o\isactrlsub o\isactrlsub l\isactrlsub e\isactrlsub a\isactrlsub n\isactrlsub P\isactrlsub a\isactrlsub r\isactrlsub a\isactrlsub m\isactrlsub e\isactrlsub t\isactrlsub e\isactrlsub r{\isacharunderscore}{\kern0pt}BooleanParameter{\isacharparenright}{\kern0pt}\endisatagproof
\isadelimproof
\endisadelimproof
}%
\SNIP{lemmas:--0}{%
\setisabellecontext{Brake{\isacharunderscore}{\kern0pt}System}%
\isakeywordONE{lemmas}\isamarkupfalse%
\ {\isacharbrackleft}{\kern0pt}simp{\isacharbrackright}{\kern0pt}\ {\isacharequal}{\kern0pt}\isanewline}%
\SNIP{lemmas:--1}{%
\ \ OclAsType\isactrlsub B\isactrlsub r\isactrlsub a\isactrlsub k\isactrlsub e\isactrlsub S\isactrlsub y\isactrlsub s\isactrlsub t\isactrlsub e\isactrlsub m{\isacharunderscore}{\kern0pt}BrakeSystem\ OclAsType\isactrlsub B\isactrlsub r\isactrlsub a\isactrlsub k\isactrlsub e\isactrlsub C\isactrlsub o\isactrlsub m\isactrlsub p\isactrlsub o\isactrlsub n\isactrlsub e\isactrlsub n\isactrlsub t{\isacharunderscore}{\kern0pt}BrakeComponent\isanewline}%
\SNIP{lemmas:--2}{%
\ \ OclAsType\isactrlsub A\isactrlsub B\isactrlsub S\isactrlsub S\isactrlsub e\isactrlsub n\isactrlsub s\isactrlsub o\isactrlsub r{\isacharunderscore}{\kern0pt}ABSSensor\ OclAsType\isactrlsub B\isactrlsub r\isactrlsub a\isactrlsub k\isactrlsub e\isactrlsub C\isactrlsub a\isactrlsub l\isactrlsub i\isactrlsub p\isactrlsub e\isactrlsub r{\isacharunderscore}{\kern0pt}BrakeCaliper\isanewline}%
\SNIP{lemmas:--3}{%
\ \ OclAsType\isactrlsub B\isactrlsub r\isactrlsub a\isactrlsub k\isactrlsub e\isactrlsub H\isactrlsub o\isactrlsub s\isactrlsub e{\isacharunderscore}{\kern0pt}BrakeHose\ OclAsType\isactrlsub B\isactrlsub r\isactrlsub a\isactrlsub k\isactrlsub e\isactrlsub D\isactrlsub i\isactrlsub s\isactrlsub k{\isacharunderscore}{\kern0pt}BrakeDisk\isanewline}%
\SNIP{lemmas:--4}{%
\ \ OclAsType\isactrlsub B\isactrlsub r\isactrlsub a\isactrlsub k\isactrlsub e\isactrlsub P\isactrlsub a\isactrlsub d{\isacharunderscore}{\kern0pt}BrakePad\ OclAsType\isactrlsub C\isactrlsub A\isactrlsub D\isactrlsub {\isacharunderscore}{\kern0pt}\isactrlsub M\isactrlsub o\isactrlsub d\isactrlsub e\isactrlsub l{\isacharunderscore}{\kern0pt}CAD{\isacharunderscore}{\kern0pt}Model\isanewline}%
\SNIP{lemmas:--5}{%
\ \ OclAsType\isactrlsub N\isactrlsub a\isactrlsub m\isactrlsub e\isactrlsub s\isactrlsub p\isactrlsub a\isactrlsub c\isactrlsub e{\isacharunderscore}{\kern0pt}Namespace\ OclAsType\isactrlsub P\isactrlsub a\isactrlsub r\isactrlsub a\isactrlsub m\isactrlsub e\isactrlsub t\isactrlsub e\isactrlsub r{\isacharunderscore}{\kern0pt}Parameter\isanewline}%
\SNIP{lemmas:--6}{%
\ \ OclAsType\isactrlsub N\isactrlsub u\isactrlsub m\isactrlsub e\isactrlsub r\isactrlsub i\isactrlsub c\isactrlsub P\isactrlsub a\isactrlsub r\isactrlsub a\isactrlsub m\isactrlsub e\isactrlsub t\isactrlsub e\isactrlsub r{\isacharunderscore}{\kern0pt}NumericParameter\ OclAsType\isactrlsub S\isactrlsub t\isactrlsub r\isactrlsub i\isactrlsub n\isactrlsub g\isactrlsub P\isactrlsub a\isactrlsub r\isactrlsub a\isactrlsub m\isactrlsub e\isactrlsub t\isactrlsub e\isactrlsub r{\isacharunderscore}{\kern0pt}StringParameter\isanewline}%
\SNIP{lemmas:--7}{%
\ \ OclAsType\isactrlsub B\isactrlsub o\isactrlsub o\isactrlsub l\isactrlsub e\isactrlsub a\isactrlsub n\isactrlsub P\isactrlsub a\isactrlsub r\isactrlsub a\isactrlsub m\isactrlsub e\isactrlsub t\isactrlsub e\isactrlsub r{\isacharunderscore}{\kern0pt}BooleanParameter}%
\SNIP{subsubsection:dc8f54-0}{%
\setisabellecontext{Brake{\isacharunderscore}{\kern0pt}System}%
\isadelimdocument
\endisadelimdocument
\isatagdocument
Execution with Invalid or Null as Argument\isamarkuptrue%
\endisatagdocument
\isadelimdocument
\endisadelimdocument
}%
\SNIP{lemma:OclAsTypeBrakeSystem-BrakeSystem-strict-0}{%
\setisabellecontext{Brake{\isacharunderscore}{\kern0pt}System}%
\isakeywordONE{lemma}\isamarkupfalse%
\ OclAsType\isactrlsub B\isactrlsub r\isactrlsub a\isactrlsub k\isactrlsub e\isactrlsub S\isactrlsub y\isactrlsub s\isactrlsub t\isactrlsub e\isactrlsub m{\isacharunderscore}{\kern0pt}BrakeSystem{\isacharunderscore}{\kern0pt}strict{\isacharcolon}{\kern0pt}\isanewline}%
\SNIP{lemma:OclAsTypeBrakeSystem-BrakeSystem-strict-1}{%
\ \ {\isachardoublequoteopen}{\isacharparenleft}{\kern0pt}invalid{\isacharcolon}{\kern0pt}{\isacharcolon}{\kern0pt}BrakeSystem{\isacharparenright}{\kern0pt}\ {\isachardot}{\kern0pt}oclAsType{\isacharparenleft}{\kern0pt}BrakeSystem{\isacharparenright}{\kern0pt}\ {\isacharequal}{\kern0pt}\ invalid{\isachardoublequoteclose}\isadelimproof
\endisadelimproof
\isanewline}%
\SNIP{lemma:OclAsTypeBrakeSystem-BrakeSystem-strict-2}{%
\isadelimproof
\ \ \endisadelimproof
\isatagproof
\isakeywordONE{by}\isamarkupfalse%
\ simp\endisatagproof
\isadelimproof
\endisadelimproof
}%
\SNIP{lemma:OclAsTypeBrakeSystem-BrakeSystem-nullstrict-0}{%
\setisabellecontext{Brake{\isacharunderscore}{\kern0pt}System}%
\isakeywordONE{lemma}\isamarkupfalse%
\ OclAsType\isactrlsub B\isactrlsub r\isactrlsub a\isactrlsub k\isactrlsub e\isactrlsub S\isactrlsub y\isactrlsub s\isactrlsub t\isactrlsub e\isactrlsub m{\isacharunderscore}{\kern0pt}BrakeSystem{\isacharunderscore}{\kern0pt}nullstrict{\isacharcolon}{\kern0pt}\isanewline}%
\SNIP{lemma:OclAsTypeBrakeSystem-BrakeSystem-nullstrict-1}{%
\ \ {\isachardoublequoteopen}{\isacharparenleft}{\kern0pt}null{\isacharcolon}{\kern0pt}{\isacharcolon}{\kern0pt}BrakeSystem{\isacharparenright}{\kern0pt}\ {\isachardot}{\kern0pt}oclAsType{\isacharparenleft}{\kern0pt}BrakeSystem{\isacharparenright}{\kern0pt}\ {\isacharequal}{\kern0pt}\ null{\isachardoublequoteclose}\isadelimproof
\endisadelimproof
\isanewline}%
\SNIP{lemma:OclAsTypeBrakeSystem-BrakeSystem-nullstrict-2}{%
\isadelimproof
\ \ \endisadelimproof
\isatagproof
\isakeywordONE{by}\isamarkupfalse%
\ simp\endisatagproof
\isadelimproof
\endisadelimproof
}%
\SNIP{lemma:OclAsTypeBrakeComponent-BrakeComponent-strict-0}{%
\setisabellecontext{Brake{\isacharunderscore}{\kern0pt}System}%
\isakeywordONE{lemma}\isamarkupfalse%
\ OclAsType\isactrlsub B\isactrlsub r\isactrlsub a\isactrlsub k\isactrlsub e\isactrlsub C\isactrlsub o\isactrlsub m\isactrlsub p\isactrlsub o\isactrlsub n\isactrlsub e\isactrlsub n\isactrlsub t{\isacharunderscore}{\kern0pt}BrakeComponent{\isacharunderscore}{\kern0pt}strict{\isacharcolon}{\kern0pt}\isanewline}%
\SNIP{lemma:OclAsTypeBrakeComponent-BrakeComponent-strict-1}{%
\ \ {\isachardoublequoteopen}{\isacharparenleft}{\kern0pt}invalid{\isacharcolon}{\kern0pt}{\isacharcolon}{\kern0pt}BrakeComponent{\isacharparenright}{\kern0pt}\ {\isachardot}{\kern0pt}oclAsType{\isacharparenleft}{\kern0pt}BrakeComponent{\isacharparenright}{\kern0pt}\ {\isacharequal}{\kern0pt}\ invalid{\isachardoublequoteclose}\isadelimproof
\endisadelimproof
\isanewline}%
\SNIP{lemma:OclAsTypeBrakeComponent-BrakeComponent-strict-2}{%
\isadelimproof
\ \ \endisadelimproof
\isatagproof
\isakeywordONE{by}\isamarkupfalse%
\ simp\endisatagproof
\isadelimproof
\endisadelimproof
}%
\SNIP{lemma:OclAsTypeBrakeComponent-BrakeComponent-nullstrict-0}{%
\setisabellecontext{Brake{\isacharunderscore}{\kern0pt}System}%
\isakeywordONE{lemma}\isamarkupfalse%
\ OclAsType\isactrlsub B\isactrlsub r\isactrlsub a\isactrlsub k\isactrlsub e\isactrlsub C\isactrlsub o\isactrlsub m\isactrlsub p\isactrlsub o\isactrlsub n\isactrlsub e\isactrlsub n\isactrlsub t{\isacharunderscore}{\kern0pt}BrakeComponent{\isacharunderscore}{\kern0pt}nullstrict{\isacharcolon}{\kern0pt}\isanewline}%
\SNIP{lemma:OclAsTypeBrakeComponent-BrakeComponent-nullstrict-1}{%
\ \ {\isachardoublequoteopen}{\isacharparenleft}{\kern0pt}null{\isacharcolon}{\kern0pt}{\isacharcolon}{\kern0pt}BrakeComponent{\isacharparenright}{\kern0pt}\ {\isachardot}{\kern0pt}oclAsType{\isacharparenleft}{\kern0pt}BrakeComponent{\isacharparenright}{\kern0pt}\ {\isacharequal}{\kern0pt}\ null{\isachardoublequoteclose}\isadelimproof
\endisadelimproof
\isanewline}%
\SNIP{lemma:OclAsTypeBrakeComponent-BrakeComponent-nullstrict-2}{%
\isadelimproof
\ \ \endisadelimproof
\isatagproof
\isakeywordONE{by}\isamarkupfalse%
\ simp\endisatagproof
\isadelimproof
\endisadelimproof
}%
\SNIP{lemma:OclAsTypeABSSensor-ABSSensor-strict-0}{%
\setisabellecontext{Brake{\isacharunderscore}{\kern0pt}System}%
\isakeywordONE{lemma}\isamarkupfalse%
\ OclAsType\isactrlsub A\isactrlsub B\isactrlsub S\isactrlsub S\isactrlsub e\isactrlsub n\isactrlsub s\isactrlsub o\isactrlsub r{\isacharunderscore}{\kern0pt}ABSSensor{\isacharunderscore}{\kern0pt}strict{\isacharcolon}{\kern0pt}\isanewline}%
\SNIP{lemma:OclAsTypeABSSensor-ABSSensor-strict-1}{%
\ \ {\isachardoublequoteopen}{\isacharparenleft}{\kern0pt}invalid{\isacharcolon}{\kern0pt}{\isacharcolon}{\kern0pt}ABSSensor{\isacharparenright}{\kern0pt}\ {\isachardot}{\kern0pt}oclAsType{\isacharparenleft}{\kern0pt}ABSSensor{\isacharparenright}{\kern0pt}\ {\isacharequal}{\kern0pt}\ invalid{\isachardoublequoteclose}\isadelimproof
\endisadelimproof
\isanewline}%
\SNIP{lemma:OclAsTypeABSSensor-ABSSensor-strict-2}{%
\isadelimproof
\ \ \endisadelimproof
\isatagproof
\isakeywordONE{by}\isamarkupfalse%
\ simp\endisatagproof
\isadelimproof
\endisadelimproof
}%
\SNIP{lemma:OclAsTypeABSSensor-ABSSensor-nullstrict-0}{%
\setisabellecontext{Brake{\isacharunderscore}{\kern0pt}System}%
\isakeywordONE{lemma}\isamarkupfalse%
\ OclAsType\isactrlsub A\isactrlsub B\isactrlsub S\isactrlsub S\isactrlsub e\isactrlsub n\isactrlsub s\isactrlsub o\isactrlsub r{\isacharunderscore}{\kern0pt}ABSSensor{\isacharunderscore}{\kern0pt}nullstrict{\isacharcolon}{\kern0pt}\isanewline}%
\SNIP{lemma:OclAsTypeABSSensor-ABSSensor-nullstrict-1}{%
\ \ {\isachardoublequoteopen}{\isacharparenleft}{\kern0pt}null{\isacharcolon}{\kern0pt}{\isacharcolon}{\kern0pt}ABSSensor{\isacharparenright}{\kern0pt}\ {\isachardot}{\kern0pt}oclAsType{\isacharparenleft}{\kern0pt}ABSSensor{\isacharparenright}{\kern0pt}\ {\isacharequal}{\kern0pt}\ null{\isachardoublequoteclose}\isadelimproof
\endisadelimproof
\isanewline}%
\SNIP{lemma:OclAsTypeABSSensor-ABSSensor-nullstrict-2}{%
\isadelimproof
\ \ \endisadelimproof
\isatagproof
\isakeywordONE{by}\isamarkupfalse%
\ simp\endisatagproof
\isadelimproof
\endisadelimproof
}%
\SNIP{lemma:OclAsTypeBrakeCaliper-BrakeCaliper-strict-0}{%
\setisabellecontext{Brake{\isacharunderscore}{\kern0pt}System}%
\isakeywordONE{lemma}\isamarkupfalse%
\ OclAsType\isactrlsub B\isactrlsub r\isactrlsub a\isactrlsub k\isactrlsub e\isactrlsub C\isactrlsub a\isactrlsub l\isactrlsub i\isactrlsub p\isactrlsub e\isactrlsub r{\isacharunderscore}{\kern0pt}BrakeCaliper{\isacharunderscore}{\kern0pt}strict{\isacharcolon}{\kern0pt}\isanewline}%
\SNIP{lemma:OclAsTypeBrakeCaliper-BrakeCaliper-strict-1}{%
\ \ {\isachardoublequoteopen}{\isacharparenleft}{\kern0pt}invalid{\isacharcolon}{\kern0pt}{\isacharcolon}{\kern0pt}BrakeCaliper{\isacharparenright}{\kern0pt}\ {\isachardot}{\kern0pt}oclAsType{\isacharparenleft}{\kern0pt}BrakeCaliper{\isacharparenright}{\kern0pt}\ {\isacharequal}{\kern0pt}\ invalid{\isachardoublequoteclose}\isadelimproof
\endisadelimproof
\isanewline}%
\SNIP{lemma:OclAsTypeBrakeCaliper-BrakeCaliper-strict-2}{%
\isadelimproof
\ \ \endisadelimproof
\isatagproof
\isakeywordONE{by}\isamarkupfalse%
\ simp\endisatagproof
\isadelimproof
\endisadelimproof
}%
\SNIP{lemma:OclAsTypeBrakeCaliper-BrakeCaliper-nullstrict-0}{%
\setisabellecontext{Brake{\isacharunderscore}{\kern0pt}System}%
\isakeywordONE{lemma}\isamarkupfalse%
\ OclAsType\isactrlsub B\isactrlsub r\isactrlsub a\isactrlsub k\isactrlsub e\isactrlsub C\isactrlsub a\isactrlsub l\isactrlsub i\isactrlsub p\isactrlsub e\isactrlsub r{\isacharunderscore}{\kern0pt}BrakeCaliper{\isacharunderscore}{\kern0pt}nullstrict{\isacharcolon}{\kern0pt}\isanewline}%
\SNIP{lemma:OclAsTypeBrakeCaliper-BrakeCaliper-nullstrict-1}{%
\ \ {\isachardoublequoteopen}{\isacharparenleft}{\kern0pt}null{\isacharcolon}{\kern0pt}{\isacharcolon}{\kern0pt}BrakeCaliper{\isacharparenright}{\kern0pt}\ {\isachardot}{\kern0pt}oclAsType{\isacharparenleft}{\kern0pt}BrakeCaliper{\isacharparenright}{\kern0pt}\ {\isacharequal}{\kern0pt}\ null{\isachardoublequoteclose}\isadelimproof
\endisadelimproof
\isanewline}%
\SNIP{lemma:OclAsTypeBrakeCaliper-BrakeCaliper-nullstrict-2}{%
\isadelimproof
\ \ \endisadelimproof
\isatagproof
\isakeywordONE{by}\isamarkupfalse%
\ simp\endisatagproof
\isadelimproof
\endisadelimproof
}%
\SNIP{lemma:OclAsTypeBrakeHose-BrakeHose-strict-0}{%
\setisabellecontext{Brake{\isacharunderscore}{\kern0pt}System}%
\isakeywordONE{lemma}\isamarkupfalse%
\ OclAsType\isactrlsub B\isactrlsub r\isactrlsub a\isactrlsub k\isactrlsub e\isactrlsub H\isactrlsub o\isactrlsub s\isactrlsub e{\isacharunderscore}{\kern0pt}BrakeHose{\isacharunderscore}{\kern0pt}strict{\isacharcolon}{\kern0pt}\isanewline}%
\SNIP{lemma:OclAsTypeBrakeHose-BrakeHose-strict-1}{%
\ \ {\isachardoublequoteopen}{\isacharparenleft}{\kern0pt}invalid{\isacharcolon}{\kern0pt}{\isacharcolon}{\kern0pt}BrakeHose{\isacharparenright}{\kern0pt}\ {\isachardot}{\kern0pt}oclAsType{\isacharparenleft}{\kern0pt}BrakeHose{\isacharparenright}{\kern0pt}\ {\isacharequal}{\kern0pt}\ invalid{\isachardoublequoteclose}\isadelimproof
\endisadelimproof
\isanewline}%
\SNIP{lemma:OclAsTypeBrakeHose-BrakeHose-strict-2}{%
\isadelimproof
\ \ \endisadelimproof
\isatagproof
\isakeywordONE{by}\isamarkupfalse%
\ simp\endisatagproof
\isadelimproof
\endisadelimproof
}%
\SNIP{lemma:OclAsTypeBrakeHose-BrakeHose-nullstrict-0}{%
\setisabellecontext{Brake{\isacharunderscore}{\kern0pt}System}%
\isakeywordONE{lemma}\isamarkupfalse%
\ OclAsType\isactrlsub B\isactrlsub r\isactrlsub a\isactrlsub k\isactrlsub e\isactrlsub H\isactrlsub o\isactrlsub s\isactrlsub e{\isacharunderscore}{\kern0pt}BrakeHose{\isacharunderscore}{\kern0pt}nullstrict{\isacharcolon}{\kern0pt}\isanewline}%
\SNIP{lemma:OclAsTypeBrakeHose-BrakeHose-nullstrict-1}{%
\ \ {\isachardoublequoteopen}{\isacharparenleft}{\kern0pt}null{\isacharcolon}{\kern0pt}{\isacharcolon}{\kern0pt}BrakeHose{\isacharparenright}{\kern0pt}\ {\isachardot}{\kern0pt}oclAsType{\isacharparenleft}{\kern0pt}BrakeHose{\isacharparenright}{\kern0pt}\ {\isacharequal}{\kern0pt}\ null{\isachardoublequoteclose}\isadelimproof
\endisadelimproof
\isanewline}%
\SNIP{lemma:OclAsTypeBrakeHose-BrakeHose-nullstrict-2}{%
\isadelimproof
\ \ \endisadelimproof
\isatagproof
\isakeywordONE{by}\isamarkupfalse%
\ simp\endisatagproof
\isadelimproof
\endisadelimproof
}%
\SNIP{lemma:OclAsTypeBrakeDisk-BrakeDisk-strict-0}{%
\setisabellecontext{Brake{\isacharunderscore}{\kern0pt}System}%
\isakeywordONE{lemma}\isamarkupfalse%
\ OclAsType\isactrlsub B\isactrlsub r\isactrlsub a\isactrlsub k\isactrlsub e\isactrlsub D\isactrlsub i\isactrlsub s\isactrlsub k{\isacharunderscore}{\kern0pt}BrakeDisk{\isacharunderscore}{\kern0pt}strict{\isacharcolon}{\kern0pt}\isanewline}%
\SNIP{lemma:OclAsTypeBrakeDisk-BrakeDisk-strict-1}{%
\ \ {\isachardoublequoteopen}{\isacharparenleft}{\kern0pt}invalid{\isacharcolon}{\kern0pt}{\isacharcolon}{\kern0pt}BrakeDisk{\isacharparenright}{\kern0pt}\ {\isachardot}{\kern0pt}oclAsType{\isacharparenleft}{\kern0pt}BrakeDisk{\isacharparenright}{\kern0pt}\ {\isacharequal}{\kern0pt}\ invalid{\isachardoublequoteclose}\isadelimproof
\endisadelimproof
\isanewline}%
\SNIP{lemma:OclAsTypeBrakeDisk-BrakeDisk-strict-2}{%
\isadelimproof
\ \ \endisadelimproof
\isatagproof
\isakeywordONE{by}\isamarkupfalse%
\ simp\endisatagproof
\isadelimproof
\endisadelimproof
}%
\SNIP{lemma:OclAsTypeBrakeDisk-BrakeDisk-nullstrict-0}{%
\setisabellecontext{Brake{\isacharunderscore}{\kern0pt}System}%
\isakeywordONE{lemma}\isamarkupfalse%
\ OclAsType\isactrlsub B\isactrlsub r\isactrlsub a\isactrlsub k\isactrlsub e\isactrlsub D\isactrlsub i\isactrlsub s\isactrlsub k{\isacharunderscore}{\kern0pt}BrakeDisk{\isacharunderscore}{\kern0pt}nullstrict{\isacharcolon}{\kern0pt}\isanewline}%
\SNIP{lemma:OclAsTypeBrakeDisk-BrakeDisk-nullstrict-1}{%
\ \ {\isachardoublequoteopen}{\isacharparenleft}{\kern0pt}null{\isacharcolon}{\kern0pt}{\isacharcolon}{\kern0pt}BrakeDisk{\isacharparenright}{\kern0pt}\ {\isachardot}{\kern0pt}oclAsType{\isacharparenleft}{\kern0pt}BrakeDisk{\isacharparenright}{\kern0pt}\ {\isacharequal}{\kern0pt}\ null{\isachardoublequoteclose}\isadelimproof
\endisadelimproof
\isanewline}%
\SNIP{lemma:OclAsTypeBrakeDisk-BrakeDisk-nullstrict-2}{%
\isadelimproof
\ \ \endisadelimproof
\isatagproof
\isakeywordONE{by}\isamarkupfalse%
\ simp\endisatagproof
\isadelimproof
\endisadelimproof
}%
\SNIP{lemma:OclAsTypeBrakePad-BrakePad-strict-0}{%
\setisabellecontext{Brake{\isacharunderscore}{\kern0pt}System}%
\isakeywordONE{lemma}\isamarkupfalse%
\ OclAsType\isactrlsub B\isactrlsub r\isactrlsub a\isactrlsub k\isactrlsub e\isactrlsub P\isactrlsub a\isactrlsub d{\isacharunderscore}{\kern0pt}BrakePad{\isacharunderscore}{\kern0pt}strict{\isacharcolon}{\kern0pt}\isanewline}%
\SNIP{lemma:OclAsTypeBrakePad-BrakePad-strict-1}{%
\ \ {\isachardoublequoteopen}{\isacharparenleft}{\kern0pt}invalid{\isacharcolon}{\kern0pt}{\isacharcolon}{\kern0pt}BrakePad{\isacharparenright}{\kern0pt}\ {\isachardot}{\kern0pt}oclAsType{\isacharparenleft}{\kern0pt}BrakePad{\isacharparenright}{\kern0pt}\ {\isacharequal}{\kern0pt}\ invalid{\isachardoublequoteclose}\isadelimproof
\endisadelimproof
\isanewline}%
\SNIP{lemma:OclAsTypeBrakePad-BrakePad-strict-2}{%
\isadelimproof
\ \ \endisadelimproof
\isatagproof
\isakeywordONE{by}\isamarkupfalse%
\ simp\endisatagproof
\isadelimproof
\endisadelimproof
}%
\SNIP{lemma:OclAsTypeBrakePad-BrakePad-nullstrict-0}{%
\setisabellecontext{Brake{\isacharunderscore}{\kern0pt}System}%
\isakeywordONE{lemma}\isamarkupfalse%
\ OclAsType\isactrlsub B\isactrlsub r\isactrlsub a\isactrlsub k\isactrlsub e\isactrlsub P\isactrlsub a\isactrlsub d{\isacharunderscore}{\kern0pt}BrakePad{\isacharunderscore}{\kern0pt}nullstrict{\isacharcolon}{\kern0pt}\isanewline}%
\SNIP{lemma:OclAsTypeBrakePad-BrakePad-nullstrict-1}{%
\ \ {\isachardoublequoteopen}{\isacharparenleft}{\kern0pt}null{\isacharcolon}{\kern0pt}{\isacharcolon}{\kern0pt}BrakePad{\isacharparenright}{\kern0pt}\ {\isachardot}{\kern0pt}oclAsType{\isacharparenleft}{\kern0pt}BrakePad{\isacharparenright}{\kern0pt}\ {\isacharequal}{\kern0pt}\ null{\isachardoublequoteclose}\isadelimproof
\endisadelimproof
\isanewline}%
\SNIP{lemma:OclAsTypeBrakePad-BrakePad-nullstrict-2}{%
\isadelimproof
\ \ \endisadelimproof
\isatagproof
\isakeywordONE{by}\isamarkupfalse%
\ simp\endisatagproof
\isadelimproof
\endisadelimproof
}%
\SNIP{lemma:OclAsTypeCAD-Model-CAD-Model-strict-0}{%
\setisabellecontext{Brake{\isacharunderscore}{\kern0pt}System}%
\isakeywordONE{lemma}\isamarkupfalse%
\ OclAsType\isactrlsub C\isactrlsub A\isactrlsub D\isactrlsub {\isacharunderscore}{\kern0pt}\isactrlsub M\isactrlsub o\isactrlsub d\isactrlsub e\isactrlsub l{\isacharunderscore}{\kern0pt}CAD{\isacharunderscore}{\kern0pt}Model{\isacharunderscore}{\kern0pt}strict{\isacharcolon}{\kern0pt}\isanewline}%
\SNIP{lemma:OclAsTypeCAD-Model-CAD-Model-strict-1}{%
\ \ {\isachardoublequoteopen}{\isacharparenleft}{\kern0pt}invalid{\isacharcolon}{\kern0pt}{\isacharcolon}{\kern0pt}CAD{\isacharunderscore}{\kern0pt}Model{\isacharparenright}{\kern0pt}\ {\isachardot}{\kern0pt}oclAsType{\isacharparenleft}{\kern0pt}CAD{\isacharunderscore}{\kern0pt}Model{\isacharparenright}{\kern0pt}\ {\isacharequal}{\kern0pt}\ invalid{\isachardoublequoteclose}\isadelimproof
\endisadelimproof
\isanewline}%
\SNIP{lemma:OclAsTypeCAD-Model-CAD-Model-strict-2}{%
\isadelimproof
\ \ \endisadelimproof
\isatagproof
\isakeywordONE{by}\isamarkupfalse%
\ simp\endisatagproof
\isadelimproof
\endisadelimproof
}%
\SNIP{lemma:OclAsTypeCAD-Model-CAD-Model-nullstrict-0}{%
\setisabellecontext{Brake{\isacharunderscore}{\kern0pt}System}%
\isakeywordONE{lemma}\isamarkupfalse%
\ OclAsType\isactrlsub C\isactrlsub A\isactrlsub D\isactrlsub {\isacharunderscore}{\kern0pt}\isactrlsub M\isactrlsub o\isactrlsub d\isactrlsub e\isactrlsub l{\isacharunderscore}{\kern0pt}CAD{\isacharunderscore}{\kern0pt}Model{\isacharunderscore}{\kern0pt}nullstrict{\isacharcolon}{\kern0pt}\isanewline}%
\SNIP{lemma:OclAsTypeCAD-Model-CAD-Model-nullstrict-1}{%
\ \ {\isachardoublequoteopen}{\isacharparenleft}{\kern0pt}null{\isacharcolon}{\kern0pt}{\isacharcolon}{\kern0pt}CAD{\isacharunderscore}{\kern0pt}Model{\isacharparenright}{\kern0pt}\ {\isachardot}{\kern0pt}oclAsType{\isacharparenleft}{\kern0pt}CAD{\isacharunderscore}{\kern0pt}Model{\isacharparenright}{\kern0pt}\ {\isacharequal}{\kern0pt}\ null{\isachardoublequoteclose}\isadelimproof
\endisadelimproof
\isanewline}%
\SNIP{lemma:OclAsTypeCAD-Model-CAD-Model-nullstrict-2}{%
\isadelimproof
\ \ \endisadelimproof
\isatagproof
\isakeywordONE{by}\isamarkupfalse%
\ simp\endisatagproof
\isadelimproof
\endisadelimproof
}%
\SNIP{lemma:OclAsTypeNamespace-Namespace-strict-0}{%
\setisabellecontext{Brake{\isacharunderscore}{\kern0pt}System}%
\isakeywordONE{lemma}\isamarkupfalse%
\ OclAsType\isactrlsub N\isactrlsub a\isactrlsub m\isactrlsub e\isactrlsub s\isactrlsub p\isactrlsub a\isactrlsub c\isactrlsub e{\isacharunderscore}{\kern0pt}Namespace{\isacharunderscore}{\kern0pt}strict{\isacharcolon}{\kern0pt}\isanewline}%
\SNIP{lemma:OclAsTypeNamespace-Namespace-strict-1}{%
\ \ {\isachardoublequoteopen}{\isacharparenleft}{\kern0pt}invalid{\isacharcolon}{\kern0pt}{\isacharcolon}{\kern0pt}Namespace{\isacharparenright}{\kern0pt}\ {\isachardot}{\kern0pt}oclAsType{\isacharparenleft}{\kern0pt}Namespace{\isacharparenright}{\kern0pt}\ {\isacharequal}{\kern0pt}\ invalid{\isachardoublequoteclose}\isadelimproof
\endisadelimproof
\isanewline}%
\SNIP{lemma:OclAsTypeNamespace-Namespace-strict-2}{%
\isadelimproof
\ \ \endisadelimproof
\isatagproof
\isakeywordONE{by}\isamarkupfalse%
\ simp\endisatagproof
\isadelimproof
\endisadelimproof
}%
\SNIP{lemma:OclAsTypeNamespace-Namespace-nullstrict-0}{%
\setisabellecontext{Brake{\isacharunderscore}{\kern0pt}System}%
\isakeywordONE{lemma}\isamarkupfalse%
\ OclAsType\isactrlsub N\isactrlsub a\isactrlsub m\isactrlsub e\isactrlsub s\isactrlsub p\isactrlsub a\isactrlsub c\isactrlsub e{\isacharunderscore}{\kern0pt}Namespace{\isacharunderscore}{\kern0pt}nullstrict{\isacharcolon}{\kern0pt}\isanewline}%
\SNIP{lemma:OclAsTypeNamespace-Namespace-nullstrict-1}{%
\ \ {\isachardoublequoteopen}{\isacharparenleft}{\kern0pt}null{\isacharcolon}{\kern0pt}{\isacharcolon}{\kern0pt}Namespace{\isacharparenright}{\kern0pt}\ {\isachardot}{\kern0pt}oclAsType{\isacharparenleft}{\kern0pt}Namespace{\isacharparenright}{\kern0pt}\ {\isacharequal}{\kern0pt}\ null{\isachardoublequoteclose}\isadelimproof
\endisadelimproof
\isanewline}%
\SNIP{lemma:OclAsTypeNamespace-Namespace-nullstrict-2}{%
\isadelimproof
\ \ \endisadelimproof
\isatagproof
\isakeywordONE{by}\isamarkupfalse%
\ simp\endisatagproof
\isadelimproof
\endisadelimproof
}%
\SNIP{lemma:OclAsTypeParameter-Parameter-strict-0}{%
\setisabellecontext{Brake{\isacharunderscore}{\kern0pt}System}%
\isakeywordONE{lemma}\isamarkupfalse%
\ OclAsType\isactrlsub P\isactrlsub a\isactrlsub r\isactrlsub a\isactrlsub m\isactrlsub e\isactrlsub t\isactrlsub e\isactrlsub r{\isacharunderscore}{\kern0pt}Parameter{\isacharunderscore}{\kern0pt}strict{\isacharcolon}{\kern0pt}\isanewline}%
\SNIP{lemma:OclAsTypeParameter-Parameter-strict-1}{%
\ \ {\isachardoublequoteopen}{\isacharparenleft}{\kern0pt}invalid{\isacharcolon}{\kern0pt}{\isacharcolon}{\kern0pt}Parameter{\isacharparenright}{\kern0pt}\ {\isachardot}{\kern0pt}oclAsType{\isacharparenleft}{\kern0pt}Parameter{\isacharparenright}{\kern0pt}\ {\isacharequal}{\kern0pt}\ invalid{\isachardoublequoteclose}\isadelimproof
\endisadelimproof
\isanewline}%
\SNIP{lemma:OclAsTypeParameter-Parameter-strict-2}{%
\isadelimproof
\ \ \endisadelimproof
\isatagproof
\isakeywordONE{by}\isamarkupfalse%
\ simp\endisatagproof
\isadelimproof
\endisadelimproof
}%
\SNIP{lemma:OclAsTypeParameter-Parameter-nullstrict-0}{%
\setisabellecontext{Brake{\isacharunderscore}{\kern0pt}System}%
\isakeywordONE{lemma}\isamarkupfalse%
\ OclAsType\isactrlsub P\isactrlsub a\isactrlsub r\isactrlsub a\isactrlsub m\isactrlsub e\isactrlsub t\isactrlsub e\isactrlsub r{\isacharunderscore}{\kern0pt}Parameter{\isacharunderscore}{\kern0pt}nullstrict{\isacharcolon}{\kern0pt}\isanewline}%
\SNIP{lemma:OclAsTypeParameter-Parameter-nullstrict-1}{%
\ \ {\isachardoublequoteopen}{\isacharparenleft}{\kern0pt}null{\isacharcolon}{\kern0pt}{\isacharcolon}{\kern0pt}Parameter{\isacharparenright}{\kern0pt}\ {\isachardot}{\kern0pt}oclAsType{\isacharparenleft}{\kern0pt}Parameter{\isacharparenright}{\kern0pt}\ {\isacharequal}{\kern0pt}\ null{\isachardoublequoteclose}\isadelimproof
\endisadelimproof
\isanewline}%
\SNIP{lemma:OclAsTypeParameter-Parameter-nullstrict-2}{%
\isadelimproof
\ \ \endisadelimproof
\isatagproof
\isakeywordONE{by}\isamarkupfalse%
\ simp\endisatagproof
\isadelimproof
\endisadelimproof
}%
\SNIP{lemma:OclAsTypeNumericParameter-NumericParameter-strict-0}{%
\setisabellecontext{Brake{\isacharunderscore}{\kern0pt}System}%
\isakeywordONE{lemma}\isamarkupfalse%
\ OclAsType\isactrlsub N\isactrlsub u\isactrlsub m\isactrlsub e\isactrlsub r\isactrlsub i\isactrlsub c\isactrlsub P\isactrlsub a\isactrlsub r\isactrlsub a\isactrlsub m\isactrlsub e\isactrlsub t\isactrlsub e\isactrlsub r{\isacharunderscore}{\kern0pt}NumericParameter{\isacharunderscore}{\kern0pt}strict{\isacharcolon}{\kern0pt}\isanewline}%
\SNIP{lemma:OclAsTypeNumericParameter-NumericParameter-strict-1}{%
\ \ {\isachardoublequoteopen}{\isacharparenleft}{\kern0pt}invalid{\isacharcolon}{\kern0pt}{\isacharcolon}{\kern0pt}NumericParameter{\isacharparenright}{\kern0pt}\ {\isachardot}{\kern0pt}oclAsType{\isacharparenleft}{\kern0pt}NumericParameter{\isacharparenright}{\kern0pt}\ {\isacharequal}{\kern0pt}\ invalid{\isachardoublequoteclose}\isadelimproof
\endisadelimproof
\isanewline}%
\SNIP{lemma:OclAsTypeNumericParameter-NumericParameter-strict-2}{%
\isadelimproof
\ \ \endisadelimproof
\isatagproof
\isakeywordONE{by}\isamarkupfalse%
\ simp\endisatagproof
\isadelimproof
\endisadelimproof
}%
\SNIP{lemma:OclAsTypeNumericParameter-NumericParameter-nullstrict-0}{%
\setisabellecontext{Brake{\isacharunderscore}{\kern0pt}System}%
\isakeywordONE{lemma}\isamarkupfalse%
\ OclAsType\isactrlsub N\isactrlsub u\isactrlsub m\isactrlsub e\isactrlsub r\isactrlsub i\isactrlsub c\isactrlsub P\isactrlsub a\isactrlsub r\isactrlsub a\isactrlsub m\isactrlsub e\isactrlsub t\isactrlsub e\isactrlsub r{\isacharunderscore}{\kern0pt}NumericParameter{\isacharunderscore}{\kern0pt}nullstrict{\isacharcolon}{\kern0pt}\isanewline}%
\SNIP{lemma:OclAsTypeNumericParameter-NumericParameter-nullstrict-1}{%
\ \ {\isachardoublequoteopen}{\isacharparenleft}{\kern0pt}null{\isacharcolon}{\kern0pt}{\isacharcolon}{\kern0pt}NumericParameter{\isacharparenright}{\kern0pt}\ {\isachardot}{\kern0pt}oclAsType{\isacharparenleft}{\kern0pt}NumericParameter{\isacharparenright}{\kern0pt}\ {\isacharequal}{\kern0pt}\ null{\isachardoublequoteclose}\isadelimproof
\endisadelimproof
\isanewline}%
\SNIP{lemma:OclAsTypeNumericParameter-NumericParameter-nullstrict-2}{%
\isadelimproof
\ \ \endisadelimproof
\isatagproof
\isakeywordONE{by}\isamarkupfalse%
\ simp\endisatagproof
\isadelimproof
\endisadelimproof
}%
\SNIP{lemma:OclAsTypeStringParameter-StringParameter-strict-0}{%
\setisabellecontext{Brake{\isacharunderscore}{\kern0pt}System}%
\isakeywordONE{lemma}\isamarkupfalse%
\ OclAsType\isactrlsub S\isactrlsub t\isactrlsub r\isactrlsub i\isactrlsub n\isactrlsub g\isactrlsub P\isactrlsub a\isactrlsub r\isactrlsub a\isactrlsub m\isactrlsub e\isactrlsub t\isactrlsub e\isactrlsub r{\isacharunderscore}{\kern0pt}StringParameter{\isacharunderscore}{\kern0pt}strict{\isacharcolon}{\kern0pt}\isanewline}%
\SNIP{lemma:OclAsTypeStringParameter-StringParameter-strict-1}{%
\ \ {\isachardoublequoteopen}{\isacharparenleft}{\kern0pt}invalid{\isacharcolon}{\kern0pt}{\isacharcolon}{\kern0pt}StringParameter{\isacharparenright}{\kern0pt}\ {\isachardot}{\kern0pt}oclAsType{\isacharparenleft}{\kern0pt}StringParameter{\isacharparenright}{\kern0pt}\ {\isacharequal}{\kern0pt}\ invalid{\isachardoublequoteclose}\isadelimproof
\endisadelimproof
\isanewline}%
\SNIP{lemma:OclAsTypeStringParameter-StringParameter-strict-2}{%
\isadelimproof
\ \ \endisadelimproof
\isatagproof
\isakeywordONE{by}\isamarkupfalse%
\ simp\endisatagproof
\isadelimproof
\endisadelimproof
}%
\SNIP{lemma:OclAsTypeStringParameter-StringParameter-nullstrict-0}{%
\setisabellecontext{Brake{\isacharunderscore}{\kern0pt}System}%
\isakeywordONE{lemma}\isamarkupfalse%
\ OclAsType\isactrlsub S\isactrlsub t\isactrlsub r\isactrlsub i\isactrlsub n\isactrlsub g\isactrlsub P\isactrlsub a\isactrlsub r\isactrlsub a\isactrlsub m\isactrlsub e\isactrlsub t\isactrlsub e\isactrlsub r{\isacharunderscore}{\kern0pt}StringParameter{\isacharunderscore}{\kern0pt}nullstrict{\isacharcolon}{\kern0pt}\isanewline}%
\SNIP{lemma:OclAsTypeStringParameter-StringParameter-nullstrict-1}{%
\ \ {\isachardoublequoteopen}{\isacharparenleft}{\kern0pt}null{\isacharcolon}{\kern0pt}{\isacharcolon}{\kern0pt}StringParameter{\isacharparenright}{\kern0pt}\ {\isachardot}{\kern0pt}oclAsType{\isacharparenleft}{\kern0pt}StringParameter{\isacharparenright}{\kern0pt}\ {\isacharequal}{\kern0pt}\ null{\isachardoublequoteclose}\isadelimproof
\endisadelimproof
\isanewline}%
\SNIP{lemma:OclAsTypeStringParameter-StringParameter-nullstrict-2}{%
\isadelimproof
\ \ \endisadelimproof
\isatagproof
\isakeywordONE{by}\isamarkupfalse%
\ simp\endisatagproof
\isadelimproof
\endisadelimproof
}%
\SNIP{lemma:OclAsTypeBooleanParameter-BooleanParameter-strict-0}{%
\setisabellecontext{Brake{\isacharunderscore}{\kern0pt}System}%
\isakeywordONE{lemma}\isamarkupfalse%
\ OclAsType\isactrlsub B\isactrlsub o\isactrlsub o\isactrlsub l\isactrlsub e\isactrlsub a\isactrlsub n\isactrlsub P\isactrlsub a\isactrlsub r\isactrlsub a\isactrlsub m\isactrlsub e\isactrlsub t\isactrlsub e\isactrlsub r{\isacharunderscore}{\kern0pt}BooleanParameter{\isacharunderscore}{\kern0pt}strict{\isacharcolon}{\kern0pt}\isanewline}%
\SNIP{lemma:OclAsTypeBooleanParameter-BooleanParameter-strict-1}{%
\ \ {\isachardoublequoteopen}{\isacharparenleft}{\kern0pt}invalid{\isacharcolon}{\kern0pt}{\isacharcolon}{\kern0pt}BooleanParameter{\isacharparenright}{\kern0pt}\ {\isachardot}{\kern0pt}oclAsType{\isacharparenleft}{\kern0pt}BooleanParameter{\isacharparenright}{\kern0pt}\ {\isacharequal}{\kern0pt}\ invalid{\isachardoublequoteclose}\isadelimproof
\endisadelimproof
\isanewline}%
\SNIP{lemma:OclAsTypeBooleanParameter-BooleanParameter-strict-2}{%
\isadelimproof
\ \ \endisadelimproof
\isatagproof
\isakeywordONE{by}\isamarkupfalse%
\ simp\endisatagproof
\isadelimproof
\endisadelimproof
}%
\SNIP{lemma:OclAsTypeBooleanParameter-BooleanParameter-nullstrict-0}{%
\setisabellecontext{Brake{\isacharunderscore}{\kern0pt}System}%
\isakeywordONE{lemma}\isamarkupfalse%
\ OclAsType\isactrlsub B\isactrlsub o\isactrlsub o\isactrlsub l\isactrlsub e\isactrlsub a\isactrlsub n\isactrlsub P\isactrlsub a\isactrlsub r\isactrlsub a\isactrlsub m\isactrlsub e\isactrlsub t\isactrlsub e\isactrlsub r{\isacharunderscore}{\kern0pt}BooleanParameter{\isacharunderscore}{\kern0pt}nullstrict{\isacharcolon}{\kern0pt}\isanewline}%
\SNIP{lemma:OclAsTypeBooleanParameter-BooleanParameter-nullstrict-1}{%
\ \ {\isachardoublequoteopen}{\isacharparenleft}{\kern0pt}null{\isacharcolon}{\kern0pt}{\isacharcolon}{\kern0pt}BooleanParameter{\isacharparenright}{\kern0pt}\ {\isachardot}{\kern0pt}oclAsType{\isacharparenleft}{\kern0pt}BooleanParameter{\isacharparenright}{\kern0pt}\ {\isacharequal}{\kern0pt}\ null{\isachardoublequoteclose}\isadelimproof
\endisadelimproof
\isanewline}%
\SNIP{lemma:OclAsTypeBooleanParameter-BooleanParameter-nullstrict-2}{%
\isadelimproof
\ \ \endisadelimproof
\isatagproof
\isakeywordONE{by}\isamarkupfalse%
\ simp\endisatagproof
\isadelimproof
\endisadelimproof
}%
\SNIP{lemma:OclAsTypeBrakeComponent-ABSSensor-strict-0}{%
\setisabellecontext{Brake{\isacharunderscore}{\kern0pt}System}%
\isakeywordONE{lemma}\isamarkupfalse%
\ OclAsType\isactrlsub B\isactrlsub r\isactrlsub a\isactrlsub k\isactrlsub e\isactrlsub C\isactrlsub o\isactrlsub m\isactrlsub p\isactrlsub o\isactrlsub n\isactrlsub e\isactrlsub n\isactrlsub t{\isacharunderscore}{\kern0pt}ABSSensor{\isacharunderscore}{\kern0pt}strict{\isacharbrackleft}{\kern0pt}simp{\isacharbrackright}{\kern0pt}{\isacharcolon}{\kern0pt}\isanewline}%
\SNIP{lemma:OclAsTypeBrakeComponent-ABSSensor-strict-1}{%
\ \ {\isachardoublequoteopen}{\isacharparenleft}{\kern0pt}invalid{\isacharcolon}{\kern0pt}{\isacharcolon}{\kern0pt}ABSSensor{\isacharparenright}{\kern0pt}\ {\isachardot}{\kern0pt}oclAsType{\isacharparenleft}{\kern0pt}BrakeComponent{\isacharparenright}{\kern0pt}\ {\isacharequal}{\kern0pt}\ invalid{\isachardoublequoteclose}\isadelimproof
\endisadelimproof
\isanewline}%
\SNIP{lemma:OclAsTypeBrakeComponent-ABSSensor-strict-2}{%
\isadelimproof
\ \ \endisadelimproof
\isatagproof
\isakeywordONE{by}\isamarkupfalse%
{\isacharparenleft}{\kern0pt}rule\ ext{\isacharcomma}{\kern0pt}\ simp\ add{\isacharcolon}{\kern0pt}\ bot{\isacharunderscore}{\kern0pt}option{\isacharunderscore}{\kern0pt}def\ invalid{\isacharunderscore}{\kern0pt}def\ OclAsType\isactrlsub B\isactrlsub r\isactrlsub a\isactrlsub k\isactrlsub e\isactrlsub C\isactrlsub o\isactrlsub m\isactrlsub p\isactrlsub o\isactrlsub n\isactrlsub e\isactrlsub n\isactrlsub t{\isacharunderscore}{\kern0pt}ABSSensor{\isacharparenright}{\kern0pt}\endisatagproof
\isadelimproof
\endisadelimproof
}%
\SNIP{lemma:OclAsTypeBrakeComponent-ABSSensor-nullstrict-0}{%
\setisabellecontext{Brake{\isacharunderscore}{\kern0pt}System}%
\isakeywordONE{lemma}\isamarkupfalse%
\ OclAsType\isactrlsub B\isactrlsub r\isactrlsub a\isactrlsub k\isactrlsub e\isactrlsub C\isactrlsub o\isactrlsub m\isactrlsub p\isactrlsub o\isactrlsub n\isactrlsub e\isactrlsub n\isactrlsub t{\isacharunderscore}{\kern0pt}ABSSensor{\isacharunderscore}{\kern0pt}nullstrict{\isacharbrackleft}{\kern0pt}simp{\isacharbrackright}{\kern0pt}{\isacharcolon}{\kern0pt}\isanewline}%
\SNIP{lemma:OclAsTypeBrakeComponent-ABSSensor-nullstrict-1}{%
\ \ {\isachardoublequoteopen}{\isacharparenleft}{\kern0pt}null{\isacharcolon}{\kern0pt}{\isacharcolon}{\kern0pt}ABSSensor{\isacharparenright}{\kern0pt}\ {\isachardot}{\kern0pt}oclAsType{\isacharparenleft}{\kern0pt}BrakeComponent{\isacharparenright}{\kern0pt}\ {\isacharequal}{\kern0pt}\ null{\isachardoublequoteclose}\isadelimproof
\endisadelimproof
\isanewline}%
\SNIP{lemma:OclAsTypeBrakeComponent-ABSSensor-nullstrict-2}{%
\isadelimproof
\ \ \endisadelimproof
\isatagproof
\isakeywordONE{by}\isamarkupfalse%
{\isacharparenleft}{\kern0pt}rule\ ext{\isacharcomma}{\kern0pt}%
\endisatagproof
\isanewline}%
\SNIP{lemma:OclAsTypeBrakeComponent-ABSSensor-nullstrict-3}{%
\isatagproof
\ \ \ \ \ \ simp\ add{\isacharcolon}{\kern0pt}\ null{\isacharunderscore}{\kern0pt}fun{\isacharunderscore}{\kern0pt}def\ null{\isacharunderscore}{\kern0pt}option{\isacharunderscore}{\kern0pt}def\ bot{\isacharunderscore}{\kern0pt}option{\isacharunderscore}{\kern0pt}def\ OclAsType\isactrlsub B\isactrlsub r\isactrlsub a\isactrlsub k\isactrlsub e\isactrlsub C\isactrlsub o\isactrlsub m\isactrlsub p\isactrlsub o\isactrlsub n\isactrlsub e\isactrlsub n\isactrlsub t{\isacharunderscore}{\kern0pt}ABSSensor{\isacharparenright}{\kern0pt}\endisatagproof
\isadelimproof
\endisadelimproof
}%
\SNIP{lemma:OclAsTypeBrakeComponent-BrakeCaliper-strict-0}{%
\setisabellecontext{Brake{\isacharunderscore}{\kern0pt}System}%
\isakeywordONE{lemma}\isamarkupfalse%
\ OclAsType\isactrlsub B\isactrlsub r\isactrlsub a\isactrlsub k\isactrlsub e\isactrlsub C\isactrlsub o\isactrlsub m\isactrlsub p\isactrlsub o\isactrlsub n\isactrlsub e\isactrlsub n\isactrlsub t{\isacharunderscore}{\kern0pt}BrakeCaliper{\isacharunderscore}{\kern0pt}strict{\isacharbrackleft}{\kern0pt}simp{\isacharbrackright}{\kern0pt}{\isacharcolon}{\kern0pt}\isanewline}%
\SNIP{lemma:OclAsTypeBrakeComponent-BrakeCaliper-strict-1}{%
\ \ {\isachardoublequoteopen}{\isacharparenleft}{\kern0pt}invalid{\isacharcolon}{\kern0pt}{\isacharcolon}{\kern0pt}BrakeCaliper{\isacharparenright}{\kern0pt}\ {\isachardot}{\kern0pt}oclAsType{\isacharparenleft}{\kern0pt}BrakeComponent{\isacharparenright}{\kern0pt}\ {\isacharequal}{\kern0pt}\ invalid{\isachardoublequoteclose}\isadelimproof
\endisadelimproof
\isanewline}%
\SNIP{lemma:OclAsTypeBrakeComponent-BrakeCaliper-strict-2}{%
\isadelimproof
\ \ \endisadelimproof
\isatagproof
\isakeywordONE{by}\isamarkupfalse%
{\isacharparenleft}{\kern0pt}rule\ ext{\isacharcomma}{\kern0pt}\ simp\ add{\isacharcolon}{\kern0pt}\ bot{\isacharunderscore}{\kern0pt}option{\isacharunderscore}{\kern0pt}def\ invalid{\isacharunderscore}{\kern0pt}def\ OclAsType\isactrlsub B\isactrlsub r\isactrlsub a\isactrlsub k\isactrlsub e\isactrlsub C\isactrlsub o\isactrlsub m\isactrlsub p\isactrlsub o\isactrlsub n\isactrlsub e\isactrlsub n\isactrlsub t{\isacharunderscore}{\kern0pt}BrakeCaliper{\isacharparenright}{\kern0pt}\endisatagproof
\isadelimproof
\endisadelimproof
}%
\SNIP{lemma:OclAsTypeBrakeComponent-BrakeCaliper-nullstrict-0}{%
\setisabellecontext{Brake{\isacharunderscore}{\kern0pt}System}%
\isakeywordONE{lemma}\isamarkupfalse%
\ OclAsType\isactrlsub B\isactrlsub r\isactrlsub a\isactrlsub k\isactrlsub e\isactrlsub C\isactrlsub o\isactrlsub m\isactrlsub p\isactrlsub o\isactrlsub n\isactrlsub e\isactrlsub n\isactrlsub t{\isacharunderscore}{\kern0pt}BrakeCaliper{\isacharunderscore}{\kern0pt}nullstrict{\isacharbrackleft}{\kern0pt}simp{\isacharbrackright}{\kern0pt}{\isacharcolon}{\kern0pt}\isanewline}%
\SNIP{lemma:OclAsTypeBrakeComponent-BrakeCaliper-nullstrict-1}{%
\ \ {\isachardoublequoteopen}{\isacharparenleft}{\kern0pt}null{\isacharcolon}{\kern0pt}{\isacharcolon}{\kern0pt}BrakeCaliper{\isacharparenright}{\kern0pt}\ {\isachardot}{\kern0pt}oclAsType{\isacharparenleft}{\kern0pt}BrakeComponent{\isacharparenright}{\kern0pt}\ {\isacharequal}{\kern0pt}\ null{\isachardoublequoteclose}\isadelimproof
\endisadelimproof
\isanewline}%
\SNIP{lemma:OclAsTypeBrakeComponent-BrakeCaliper-nullstrict-2}{%
\isadelimproof
\ \ \endisadelimproof
\isatagproof
\isakeywordONE{by}\isamarkupfalse%
{\isacharparenleft}{\kern0pt}rule\ ext{\isacharcomma}{\kern0pt}%
\endisatagproof
\isanewline}%
\SNIP{lemma:OclAsTypeBrakeComponent-BrakeCaliper-nullstrict-3}{%
\isatagproof
\ \ \ \ \ \ simp\ add{\isacharcolon}{\kern0pt}\ null{\isacharunderscore}{\kern0pt}fun{\isacharunderscore}{\kern0pt}def\ null{\isacharunderscore}{\kern0pt}option{\isacharunderscore}{\kern0pt}def\ bot{\isacharunderscore}{\kern0pt}option{\isacharunderscore}{\kern0pt}def\ OclAsType\isactrlsub B\isactrlsub r\isactrlsub a\isactrlsub k\isactrlsub e\isactrlsub C\isactrlsub o\isactrlsub m\isactrlsub p\isactrlsub o\isactrlsub n\isactrlsub e\isactrlsub n\isactrlsub t{\isacharunderscore}{\kern0pt}BrakeCaliper{\isacharparenright}{\kern0pt}\endisatagproof
\isadelimproof
\endisadelimproof
}%
\SNIP{lemma:OclAsTypeBrakeComponent-BrakeHose-strict-0}{%
\setisabellecontext{Brake{\isacharunderscore}{\kern0pt}System}%
\isakeywordONE{lemma}\isamarkupfalse%
\ OclAsType\isactrlsub B\isactrlsub r\isactrlsub a\isactrlsub k\isactrlsub e\isactrlsub C\isactrlsub o\isactrlsub m\isactrlsub p\isactrlsub o\isactrlsub n\isactrlsub e\isactrlsub n\isactrlsub t{\isacharunderscore}{\kern0pt}BrakeHose{\isacharunderscore}{\kern0pt}strict{\isacharbrackleft}{\kern0pt}simp{\isacharbrackright}{\kern0pt}{\isacharcolon}{\kern0pt}\isanewline}%
\SNIP{lemma:OclAsTypeBrakeComponent-BrakeHose-strict-1}{%
\ \ {\isachardoublequoteopen}{\isacharparenleft}{\kern0pt}invalid{\isacharcolon}{\kern0pt}{\isacharcolon}{\kern0pt}BrakeHose{\isacharparenright}{\kern0pt}\ {\isachardot}{\kern0pt}oclAsType{\isacharparenleft}{\kern0pt}BrakeComponent{\isacharparenright}{\kern0pt}\ {\isacharequal}{\kern0pt}\ invalid{\isachardoublequoteclose}\isadelimproof
\endisadelimproof
\isanewline}%
\SNIP{lemma:OclAsTypeBrakeComponent-BrakeHose-strict-2}{%
\isadelimproof
\ \ \endisadelimproof
\isatagproof
\isakeywordONE{by}\isamarkupfalse%
{\isacharparenleft}{\kern0pt}rule\ ext{\isacharcomma}{\kern0pt}\ simp\ add{\isacharcolon}{\kern0pt}\ bot{\isacharunderscore}{\kern0pt}option{\isacharunderscore}{\kern0pt}def\ invalid{\isacharunderscore}{\kern0pt}def\ OclAsType\isactrlsub B\isactrlsub r\isactrlsub a\isactrlsub k\isactrlsub e\isactrlsub C\isactrlsub o\isactrlsub m\isactrlsub p\isactrlsub o\isactrlsub n\isactrlsub e\isactrlsub n\isactrlsub t{\isacharunderscore}{\kern0pt}BrakeHose{\isacharparenright}{\kern0pt}\endisatagproof
\isadelimproof
\endisadelimproof
}%
\SNIP{lemma:OclAsTypeBrakeComponent-BrakeHose-nullstrict-0}{%
\setisabellecontext{Brake{\isacharunderscore}{\kern0pt}System}%
\isakeywordONE{lemma}\isamarkupfalse%
\ OclAsType\isactrlsub B\isactrlsub r\isactrlsub a\isactrlsub k\isactrlsub e\isactrlsub C\isactrlsub o\isactrlsub m\isactrlsub p\isactrlsub o\isactrlsub n\isactrlsub e\isactrlsub n\isactrlsub t{\isacharunderscore}{\kern0pt}BrakeHose{\isacharunderscore}{\kern0pt}nullstrict{\isacharbrackleft}{\kern0pt}simp{\isacharbrackright}{\kern0pt}{\isacharcolon}{\kern0pt}\isanewline}%
\SNIP{lemma:OclAsTypeBrakeComponent-BrakeHose-nullstrict-1}{%
\ \ {\isachardoublequoteopen}{\isacharparenleft}{\kern0pt}null{\isacharcolon}{\kern0pt}{\isacharcolon}{\kern0pt}BrakeHose{\isacharparenright}{\kern0pt}\ {\isachardot}{\kern0pt}oclAsType{\isacharparenleft}{\kern0pt}BrakeComponent{\isacharparenright}{\kern0pt}\ {\isacharequal}{\kern0pt}\ null{\isachardoublequoteclose}\isadelimproof
\endisadelimproof
\isanewline}%
\SNIP{lemma:OclAsTypeBrakeComponent-BrakeHose-nullstrict-2}{%
\isadelimproof
\ \ \endisadelimproof
\isatagproof
\isakeywordONE{by}\isamarkupfalse%
{\isacharparenleft}{\kern0pt}rule\ ext{\isacharcomma}{\kern0pt}%
\endisatagproof
\isanewline}%
\SNIP{lemma:OclAsTypeBrakeComponent-BrakeHose-nullstrict-3}{%
\isatagproof
\ \ \ \ \ \ simp\ add{\isacharcolon}{\kern0pt}\ null{\isacharunderscore}{\kern0pt}fun{\isacharunderscore}{\kern0pt}def\ null{\isacharunderscore}{\kern0pt}option{\isacharunderscore}{\kern0pt}def\ bot{\isacharunderscore}{\kern0pt}option{\isacharunderscore}{\kern0pt}def\ OclAsType\isactrlsub B\isactrlsub r\isactrlsub a\isactrlsub k\isactrlsub e\isactrlsub C\isactrlsub o\isactrlsub m\isactrlsub p\isactrlsub o\isactrlsub n\isactrlsub e\isactrlsub n\isactrlsub t{\isacharunderscore}{\kern0pt}BrakeHose{\isacharparenright}{\kern0pt}\endisatagproof
\isadelimproof
\endisadelimproof
}%
\SNIP{lemma:OclAsTypeBrakeComponent-BrakeDisk-strict-0}{%
\setisabellecontext{Brake{\isacharunderscore}{\kern0pt}System}%
\isakeywordONE{lemma}\isamarkupfalse%
\ OclAsType\isactrlsub B\isactrlsub r\isactrlsub a\isactrlsub k\isactrlsub e\isactrlsub C\isactrlsub o\isactrlsub m\isactrlsub p\isactrlsub o\isactrlsub n\isactrlsub e\isactrlsub n\isactrlsub t{\isacharunderscore}{\kern0pt}BrakeDisk{\isacharunderscore}{\kern0pt}strict{\isacharbrackleft}{\kern0pt}simp{\isacharbrackright}{\kern0pt}{\isacharcolon}{\kern0pt}\isanewline}%
\SNIP{lemma:OclAsTypeBrakeComponent-BrakeDisk-strict-1}{%
\ \ {\isachardoublequoteopen}{\isacharparenleft}{\kern0pt}invalid{\isacharcolon}{\kern0pt}{\isacharcolon}{\kern0pt}BrakeDisk{\isacharparenright}{\kern0pt}\ {\isachardot}{\kern0pt}oclAsType{\isacharparenleft}{\kern0pt}BrakeComponent{\isacharparenright}{\kern0pt}\ {\isacharequal}{\kern0pt}\ invalid{\isachardoublequoteclose}\isadelimproof
\endisadelimproof
\isanewline}%
\SNIP{lemma:OclAsTypeBrakeComponent-BrakeDisk-strict-2}{%
\isadelimproof
\ \ \endisadelimproof
\isatagproof
\isakeywordONE{by}\isamarkupfalse%
{\isacharparenleft}{\kern0pt}rule\ ext{\isacharcomma}{\kern0pt}\ simp\ add{\isacharcolon}{\kern0pt}\ bot{\isacharunderscore}{\kern0pt}option{\isacharunderscore}{\kern0pt}def\ invalid{\isacharunderscore}{\kern0pt}def\ OclAsType\isactrlsub B\isactrlsub r\isactrlsub a\isactrlsub k\isactrlsub e\isactrlsub C\isactrlsub o\isactrlsub m\isactrlsub p\isactrlsub o\isactrlsub n\isactrlsub e\isactrlsub n\isactrlsub t{\isacharunderscore}{\kern0pt}BrakeDisk{\isacharparenright}{\kern0pt}\endisatagproof
\isadelimproof
\endisadelimproof
}%
\SNIP{lemma:OclAsTypeBrakeComponent-BrakeDisk-nullstrict-0}{%
\setisabellecontext{Brake{\isacharunderscore}{\kern0pt}System}%
\isakeywordONE{lemma}\isamarkupfalse%
\ OclAsType\isactrlsub B\isactrlsub r\isactrlsub a\isactrlsub k\isactrlsub e\isactrlsub C\isactrlsub o\isactrlsub m\isactrlsub p\isactrlsub o\isactrlsub n\isactrlsub e\isactrlsub n\isactrlsub t{\isacharunderscore}{\kern0pt}BrakeDisk{\isacharunderscore}{\kern0pt}nullstrict{\isacharbrackleft}{\kern0pt}simp{\isacharbrackright}{\kern0pt}{\isacharcolon}{\kern0pt}\isanewline}%
\SNIP{lemma:OclAsTypeBrakeComponent-BrakeDisk-nullstrict-1}{%
\ \ {\isachardoublequoteopen}{\isacharparenleft}{\kern0pt}null{\isacharcolon}{\kern0pt}{\isacharcolon}{\kern0pt}BrakeDisk{\isacharparenright}{\kern0pt}\ {\isachardot}{\kern0pt}oclAsType{\isacharparenleft}{\kern0pt}BrakeComponent{\isacharparenright}{\kern0pt}\ {\isacharequal}{\kern0pt}\ null{\isachardoublequoteclose}\isadelimproof
\endisadelimproof
\isanewline}%
\SNIP{lemma:OclAsTypeBrakeComponent-BrakeDisk-nullstrict-2}{%
\isadelimproof
\ \ \endisadelimproof
\isatagproof
\isakeywordONE{by}\isamarkupfalse%
{\isacharparenleft}{\kern0pt}rule\ ext{\isacharcomma}{\kern0pt}%
\endisatagproof
\isanewline}%
\SNIP{lemma:OclAsTypeBrakeComponent-BrakeDisk-nullstrict-3}{%
\isatagproof
\ \ \ \ \ \ simp\ add{\isacharcolon}{\kern0pt}\ null{\isacharunderscore}{\kern0pt}fun{\isacharunderscore}{\kern0pt}def\ null{\isacharunderscore}{\kern0pt}option{\isacharunderscore}{\kern0pt}def\ bot{\isacharunderscore}{\kern0pt}option{\isacharunderscore}{\kern0pt}def\ OclAsType\isactrlsub B\isactrlsub r\isactrlsub a\isactrlsub k\isactrlsub e\isactrlsub C\isactrlsub o\isactrlsub m\isactrlsub p\isactrlsub o\isactrlsub n\isactrlsub e\isactrlsub n\isactrlsub t{\isacharunderscore}{\kern0pt}BrakeDisk{\isacharparenright}{\kern0pt}\endisatagproof
\isadelimproof
\endisadelimproof
}%
\SNIP{lemma:OclAsTypeBrakeComponent-BrakePad-strict-0}{%
\setisabellecontext{Brake{\isacharunderscore}{\kern0pt}System}%
\isakeywordONE{lemma}\isamarkupfalse%
\ OclAsType\isactrlsub B\isactrlsub r\isactrlsub a\isactrlsub k\isactrlsub e\isactrlsub C\isactrlsub o\isactrlsub m\isactrlsub p\isactrlsub o\isactrlsub n\isactrlsub e\isactrlsub n\isactrlsub t{\isacharunderscore}{\kern0pt}BrakePad{\isacharunderscore}{\kern0pt}strict{\isacharbrackleft}{\kern0pt}simp{\isacharbrackright}{\kern0pt}{\isacharcolon}{\kern0pt}\isanewline}%
\SNIP{lemma:OclAsTypeBrakeComponent-BrakePad-strict-1}{%
\ \ {\isachardoublequoteopen}{\isacharparenleft}{\kern0pt}invalid{\isacharcolon}{\kern0pt}{\isacharcolon}{\kern0pt}BrakePad{\isacharparenright}{\kern0pt}\ {\isachardot}{\kern0pt}oclAsType{\isacharparenleft}{\kern0pt}BrakeComponent{\isacharparenright}{\kern0pt}\ {\isacharequal}{\kern0pt}\ invalid{\isachardoublequoteclose}\isadelimproof
\endisadelimproof
\isanewline}%
\SNIP{lemma:OclAsTypeBrakeComponent-BrakePad-strict-2}{%
\isadelimproof
\ \ \endisadelimproof
\isatagproof
\isakeywordONE{by}\isamarkupfalse%
{\isacharparenleft}{\kern0pt}rule\ ext{\isacharcomma}{\kern0pt}\ simp\ add{\isacharcolon}{\kern0pt}\ bot{\isacharunderscore}{\kern0pt}option{\isacharunderscore}{\kern0pt}def\ invalid{\isacharunderscore}{\kern0pt}def\ OclAsType\isactrlsub B\isactrlsub r\isactrlsub a\isactrlsub k\isactrlsub e\isactrlsub C\isactrlsub o\isactrlsub m\isactrlsub p\isactrlsub o\isactrlsub n\isactrlsub e\isactrlsub n\isactrlsub t{\isacharunderscore}{\kern0pt}BrakePad{\isacharparenright}{\kern0pt}\endisatagproof
\isadelimproof
\endisadelimproof
}%
\SNIP{lemma:OclAsTypeBrakeComponent-BrakePad-nullstrict-0}{%
\setisabellecontext{Brake{\isacharunderscore}{\kern0pt}System}%
\isakeywordONE{lemma}\isamarkupfalse%
\ OclAsType\isactrlsub B\isactrlsub r\isactrlsub a\isactrlsub k\isactrlsub e\isactrlsub C\isactrlsub o\isactrlsub m\isactrlsub p\isactrlsub o\isactrlsub n\isactrlsub e\isactrlsub n\isactrlsub t{\isacharunderscore}{\kern0pt}BrakePad{\isacharunderscore}{\kern0pt}nullstrict{\isacharbrackleft}{\kern0pt}simp{\isacharbrackright}{\kern0pt}{\isacharcolon}{\kern0pt}\isanewline}%
\SNIP{lemma:OclAsTypeBrakeComponent-BrakePad-nullstrict-1}{%
\ \ {\isachardoublequoteopen}{\isacharparenleft}{\kern0pt}null{\isacharcolon}{\kern0pt}{\isacharcolon}{\kern0pt}BrakePad{\isacharparenright}{\kern0pt}\ {\isachardot}{\kern0pt}oclAsType{\isacharparenleft}{\kern0pt}BrakeComponent{\isacharparenright}{\kern0pt}\ {\isacharequal}{\kern0pt}\ null{\isachardoublequoteclose}\isadelimproof
\endisadelimproof
\isanewline}%
\SNIP{lemma:OclAsTypeBrakeComponent-BrakePad-nullstrict-2}{%
\isadelimproof
\ \ \endisadelimproof
\isatagproof
\isakeywordONE{by}\isamarkupfalse%
{\isacharparenleft}{\kern0pt}rule\ ext{\isacharcomma}{\kern0pt}%
\endisatagproof
\isanewline}%
\SNIP{lemma:OclAsTypeBrakeComponent-BrakePad-nullstrict-3}{%
\isatagproof
\ \ \ \ \ \ simp\ add{\isacharcolon}{\kern0pt}\ null{\isacharunderscore}{\kern0pt}fun{\isacharunderscore}{\kern0pt}def\ null{\isacharunderscore}{\kern0pt}option{\isacharunderscore}{\kern0pt}def\ bot{\isacharunderscore}{\kern0pt}option{\isacharunderscore}{\kern0pt}def\ OclAsType\isactrlsub B\isactrlsub r\isactrlsub a\isactrlsub k\isactrlsub e\isactrlsub C\isactrlsub o\isactrlsub m\isactrlsub p\isactrlsub o\isactrlsub n\isactrlsub e\isactrlsub n\isactrlsub t{\isacharunderscore}{\kern0pt}BrakePad{\isacharparenright}{\kern0pt}\endisatagproof
\isadelimproof
\endisadelimproof
}%
\SNIP{lemma:OclAsTypeParameter-NumericParameter-strict-0}{%
\setisabellecontext{Brake{\isacharunderscore}{\kern0pt}System}%
\isakeywordONE{lemma}\isamarkupfalse%
\ OclAsType\isactrlsub P\isactrlsub a\isactrlsub r\isactrlsub a\isactrlsub m\isactrlsub e\isactrlsub t\isactrlsub e\isactrlsub r{\isacharunderscore}{\kern0pt}NumericParameter{\isacharunderscore}{\kern0pt}strict{\isacharbrackleft}{\kern0pt}simp{\isacharbrackright}{\kern0pt}{\isacharcolon}{\kern0pt}\isanewline}%
\SNIP{lemma:OclAsTypeParameter-NumericParameter-strict-1}{%
\ \ {\isachardoublequoteopen}{\isacharparenleft}{\kern0pt}invalid{\isacharcolon}{\kern0pt}{\isacharcolon}{\kern0pt}NumericParameter{\isacharparenright}{\kern0pt}\ {\isachardot}{\kern0pt}oclAsType{\isacharparenleft}{\kern0pt}Parameter{\isacharparenright}{\kern0pt}\ {\isacharequal}{\kern0pt}\ invalid{\isachardoublequoteclose}\isadelimproof
\endisadelimproof
\isanewline}%
\SNIP{lemma:OclAsTypeParameter-NumericParameter-strict-2}{%
\isadelimproof
\ \ \endisadelimproof
\isatagproof
\isakeywordONE{by}\isamarkupfalse%
{\isacharparenleft}{\kern0pt}rule\ ext{\isacharcomma}{\kern0pt}\ simp\ add{\isacharcolon}{\kern0pt}\ bot{\isacharunderscore}{\kern0pt}option{\isacharunderscore}{\kern0pt}def\ invalid{\isacharunderscore}{\kern0pt}def\ OclAsType\isactrlsub P\isactrlsub a\isactrlsub r\isactrlsub a\isactrlsub m\isactrlsub e\isactrlsub t\isactrlsub e\isactrlsub r{\isacharunderscore}{\kern0pt}NumericParameter{\isacharparenright}{\kern0pt}\endisatagproof
\isadelimproof
\endisadelimproof
}%
\SNIP{lemma:OclAsTypeParameter-NumericParameter-nullstrict-0}{%
\setisabellecontext{Brake{\isacharunderscore}{\kern0pt}System}%
\isakeywordONE{lemma}\isamarkupfalse%
\ OclAsType\isactrlsub P\isactrlsub a\isactrlsub r\isactrlsub a\isactrlsub m\isactrlsub e\isactrlsub t\isactrlsub e\isactrlsub r{\isacharunderscore}{\kern0pt}NumericParameter{\isacharunderscore}{\kern0pt}nullstrict{\isacharbrackleft}{\kern0pt}simp{\isacharbrackright}{\kern0pt}{\isacharcolon}{\kern0pt}\isanewline}%
\SNIP{lemma:OclAsTypeParameter-NumericParameter-nullstrict-1}{%
\ \ {\isachardoublequoteopen}{\isacharparenleft}{\kern0pt}null{\isacharcolon}{\kern0pt}{\isacharcolon}{\kern0pt}NumericParameter{\isacharparenright}{\kern0pt}\ {\isachardot}{\kern0pt}oclAsType{\isacharparenleft}{\kern0pt}Parameter{\isacharparenright}{\kern0pt}\ {\isacharequal}{\kern0pt}\ null{\isachardoublequoteclose}\isadelimproof
\endisadelimproof
\isanewline}%
\SNIP{lemma:OclAsTypeParameter-NumericParameter-nullstrict-2}{%
\isadelimproof
\ \ \endisadelimproof
\isatagproof
\isakeywordONE{by}\isamarkupfalse%
{\isacharparenleft}{\kern0pt}rule\ ext{\isacharcomma}{\kern0pt}%
\endisatagproof
\isanewline}%
\SNIP{lemma:OclAsTypeParameter-NumericParameter-nullstrict-3}{%
\isatagproof
\ \ \ \ \ \ simp\ add{\isacharcolon}{\kern0pt}\ null{\isacharunderscore}{\kern0pt}fun{\isacharunderscore}{\kern0pt}def\ null{\isacharunderscore}{\kern0pt}option{\isacharunderscore}{\kern0pt}def\ bot{\isacharunderscore}{\kern0pt}option{\isacharunderscore}{\kern0pt}def\ OclAsType\isactrlsub P\isactrlsub a\isactrlsub r\isactrlsub a\isactrlsub m\isactrlsub e\isactrlsub t\isactrlsub e\isactrlsub r{\isacharunderscore}{\kern0pt}NumericParameter{\isacharparenright}{\kern0pt}\endisatagproof
\isadelimproof
\endisadelimproof
}%
\SNIP{lemma:OclAsTypeParameter-StringParameter-strict-0}{%
\setisabellecontext{Brake{\isacharunderscore}{\kern0pt}System}%
\isakeywordONE{lemma}\isamarkupfalse%
\ OclAsType\isactrlsub P\isactrlsub a\isactrlsub r\isactrlsub a\isactrlsub m\isactrlsub e\isactrlsub t\isactrlsub e\isactrlsub r{\isacharunderscore}{\kern0pt}StringParameter{\isacharunderscore}{\kern0pt}strict{\isacharbrackleft}{\kern0pt}simp{\isacharbrackright}{\kern0pt}{\isacharcolon}{\kern0pt}\isanewline}%
\SNIP{lemma:OclAsTypeParameter-StringParameter-strict-1}{%
\ \ {\isachardoublequoteopen}{\isacharparenleft}{\kern0pt}invalid{\isacharcolon}{\kern0pt}{\isacharcolon}{\kern0pt}StringParameter{\isacharparenright}{\kern0pt}\ {\isachardot}{\kern0pt}oclAsType{\isacharparenleft}{\kern0pt}Parameter{\isacharparenright}{\kern0pt}\ {\isacharequal}{\kern0pt}\ invalid{\isachardoublequoteclose}\isadelimproof
\endisadelimproof
\isanewline}%
\SNIP{lemma:OclAsTypeParameter-StringParameter-strict-2}{%
\isadelimproof
\ \ \endisadelimproof
\isatagproof
\isakeywordONE{by}\isamarkupfalse%
{\isacharparenleft}{\kern0pt}rule\ ext{\isacharcomma}{\kern0pt}\ simp\ add{\isacharcolon}{\kern0pt}\ bot{\isacharunderscore}{\kern0pt}option{\isacharunderscore}{\kern0pt}def\ invalid{\isacharunderscore}{\kern0pt}def\ OclAsType\isactrlsub P\isactrlsub a\isactrlsub r\isactrlsub a\isactrlsub m\isactrlsub e\isactrlsub t\isactrlsub e\isactrlsub r{\isacharunderscore}{\kern0pt}StringParameter{\isacharparenright}{\kern0pt}\endisatagproof
\isadelimproof
\endisadelimproof
}%
\SNIP{lemma:OclAsTypeParameter-StringParameter-nullstrict-0}{%
\setisabellecontext{Brake{\isacharunderscore}{\kern0pt}System}%
\isakeywordONE{lemma}\isamarkupfalse%
\ OclAsType\isactrlsub P\isactrlsub a\isactrlsub r\isactrlsub a\isactrlsub m\isactrlsub e\isactrlsub t\isactrlsub e\isactrlsub r{\isacharunderscore}{\kern0pt}StringParameter{\isacharunderscore}{\kern0pt}nullstrict{\isacharbrackleft}{\kern0pt}simp{\isacharbrackright}{\kern0pt}{\isacharcolon}{\kern0pt}\isanewline}%
\SNIP{lemma:OclAsTypeParameter-StringParameter-nullstrict-1}{%
\ \ {\isachardoublequoteopen}{\isacharparenleft}{\kern0pt}null{\isacharcolon}{\kern0pt}{\isacharcolon}{\kern0pt}StringParameter{\isacharparenright}{\kern0pt}\ {\isachardot}{\kern0pt}oclAsType{\isacharparenleft}{\kern0pt}Parameter{\isacharparenright}{\kern0pt}\ {\isacharequal}{\kern0pt}\ null{\isachardoublequoteclose}\isadelimproof
\endisadelimproof
\isanewline}%
\SNIP{lemma:OclAsTypeParameter-StringParameter-nullstrict-2}{%
\isadelimproof
\ \ \endisadelimproof
\isatagproof
\isakeywordONE{by}\isamarkupfalse%
{\isacharparenleft}{\kern0pt}rule\ ext{\isacharcomma}{\kern0pt}%
\endisatagproof
\isanewline}%
\SNIP{lemma:OclAsTypeParameter-StringParameter-nullstrict-3}{%
\isatagproof
\ \ \ \ \ \ simp\ add{\isacharcolon}{\kern0pt}\ null{\isacharunderscore}{\kern0pt}fun{\isacharunderscore}{\kern0pt}def\ null{\isacharunderscore}{\kern0pt}option{\isacharunderscore}{\kern0pt}def\ bot{\isacharunderscore}{\kern0pt}option{\isacharunderscore}{\kern0pt}def\ OclAsType\isactrlsub P\isactrlsub a\isactrlsub r\isactrlsub a\isactrlsub m\isactrlsub e\isactrlsub t\isactrlsub e\isactrlsub r{\isacharunderscore}{\kern0pt}StringParameter{\isacharparenright}{\kern0pt}\endisatagproof
\isadelimproof
\endisadelimproof
}%
\SNIP{lemma:OclAsTypeParameter-BooleanParameter-strict-0}{%
\setisabellecontext{Brake{\isacharunderscore}{\kern0pt}System}%
\isakeywordONE{lemma}\isamarkupfalse%
\ OclAsType\isactrlsub P\isactrlsub a\isactrlsub r\isactrlsub a\isactrlsub m\isactrlsub e\isactrlsub t\isactrlsub e\isactrlsub r{\isacharunderscore}{\kern0pt}BooleanParameter{\isacharunderscore}{\kern0pt}strict{\isacharbrackleft}{\kern0pt}simp{\isacharbrackright}{\kern0pt}{\isacharcolon}{\kern0pt}\isanewline}%
\SNIP{lemma:OclAsTypeParameter-BooleanParameter-strict-1}{%
\ \ {\isachardoublequoteopen}{\isacharparenleft}{\kern0pt}invalid{\isacharcolon}{\kern0pt}{\isacharcolon}{\kern0pt}BooleanParameter{\isacharparenright}{\kern0pt}\ {\isachardot}{\kern0pt}oclAsType{\isacharparenleft}{\kern0pt}Parameter{\isacharparenright}{\kern0pt}\ {\isacharequal}{\kern0pt}\ invalid{\isachardoublequoteclose}\isadelimproof
\endisadelimproof
\isanewline}%
\SNIP{lemma:OclAsTypeParameter-BooleanParameter-strict-2}{%
\isadelimproof
\ \ \endisadelimproof
\isatagproof
\isakeywordONE{by}\isamarkupfalse%
{\isacharparenleft}{\kern0pt}rule\ ext{\isacharcomma}{\kern0pt}\ simp\ add{\isacharcolon}{\kern0pt}\ bot{\isacharunderscore}{\kern0pt}option{\isacharunderscore}{\kern0pt}def\ invalid{\isacharunderscore}{\kern0pt}def\ OclAsType\isactrlsub P\isactrlsub a\isactrlsub r\isactrlsub a\isactrlsub m\isactrlsub e\isactrlsub t\isactrlsub e\isactrlsub r{\isacharunderscore}{\kern0pt}BooleanParameter{\isacharparenright}{\kern0pt}\endisatagproof
\isadelimproof
\endisadelimproof
}%
\SNIP{lemma:OclAsTypeParameter-BooleanParameter-nullstrict-0}{%
\setisabellecontext{Brake{\isacharunderscore}{\kern0pt}System}%
\isakeywordONE{lemma}\isamarkupfalse%
\ OclAsType\isactrlsub P\isactrlsub a\isactrlsub r\isactrlsub a\isactrlsub m\isactrlsub e\isactrlsub t\isactrlsub e\isactrlsub r{\isacharunderscore}{\kern0pt}BooleanParameter{\isacharunderscore}{\kern0pt}nullstrict{\isacharbrackleft}{\kern0pt}simp{\isacharbrackright}{\kern0pt}{\isacharcolon}{\kern0pt}\isanewline}%
\SNIP{lemma:OclAsTypeParameter-BooleanParameter-nullstrict-1}{%
\ \ {\isachardoublequoteopen}{\isacharparenleft}{\kern0pt}null{\isacharcolon}{\kern0pt}{\isacharcolon}{\kern0pt}BooleanParameter{\isacharparenright}{\kern0pt}\ {\isachardot}{\kern0pt}oclAsType{\isacharparenleft}{\kern0pt}Parameter{\isacharparenright}{\kern0pt}\ {\isacharequal}{\kern0pt}\ null{\isachardoublequoteclose}\isadelimproof
\endisadelimproof
\isanewline}%
\SNIP{lemma:OclAsTypeParameter-BooleanParameter-nullstrict-2}{%
\isadelimproof
\ \ \endisadelimproof
\isatagproof
\isakeywordONE{by}\isamarkupfalse%
{\isacharparenleft}{\kern0pt}rule\ ext{\isacharcomma}{\kern0pt}%
\endisatagproof
\isanewline}%
\SNIP{lemma:OclAsTypeParameter-BooleanParameter-nullstrict-3}{%
\isatagproof
\ \ \ \ \ \ simp\ add{\isacharcolon}{\kern0pt}\ null{\isacharunderscore}{\kern0pt}fun{\isacharunderscore}{\kern0pt}def\ null{\isacharunderscore}{\kern0pt}option{\isacharunderscore}{\kern0pt}def\ bot{\isacharunderscore}{\kern0pt}option{\isacharunderscore}{\kern0pt}def\ OclAsType\isactrlsub P\isactrlsub a\isactrlsub r\isactrlsub a\isactrlsub m\isactrlsub e\isactrlsub t\isactrlsub e\isactrlsub r{\isacharunderscore}{\kern0pt}BooleanParameter{\isacharparenright}{\kern0pt}\endisatagproof
\isadelimproof
\endisadelimproof
}%
\SNIP{subsection:e30c96-0}{%
\setisabellecontext{Brake{\isacharunderscore}{\kern0pt}System}%
\isadelimdocument
\endisadelimdocument
\isatagdocument
OCL Usage of OclIsTypeOf\isamarkuptrue%
\endisatagdocument
\isadelimdocument
\endisadelimdocument
}%
\SNIP{consts:OclIsTypeOfBrakeSystem-0}{%
\setisabellecontext{Brake{\isacharunderscore}{\kern0pt}System}%
\isakeywordONE{consts}\isamarkupfalse%
\ OclIsTypeOf\isactrlsub B\isactrlsub r\isactrlsub a\isactrlsub k\isactrlsub e\isactrlsub S\isactrlsub y\isactrlsub s\isactrlsub t\isactrlsub e\isactrlsub m\ {\isacharcolon}{\kern0pt}{\isacharcolon}{\kern0pt}\ {\isachardoublequoteopen}{\isacharprime}{\kern0pt}{\isasymalpha}\ {\isasymRightarrow}\ Boolean{\isachardoublequoteclose}\ {\isacharparenleft}{\kern0pt}{\isachardoublequoteopen}{\isacharparenleft}{\kern0pt}{\isacharunderscore}{\kern0pt}{\isacharparenright}{\kern0pt}{\isachardot}{\kern0pt}oclIsTypeOf{\isacharprime}{\kern0pt}{\isacharparenleft}{\kern0pt}BrakeSystem{\isacharprime}{\kern0pt}{\isacharparenright}{\kern0pt}{\isachardoublequoteclose}{\isacharparenright}{\kern0pt}}%
\SNIP{consts:OclIsTypeOfBrakeComponent-0}{%
\setisabellecontext{Brake{\isacharunderscore}{\kern0pt}System}%
\isakeywordONE{consts}\isamarkupfalse%
\ OclIsTypeOf\isactrlsub B\isactrlsub r\isactrlsub a\isactrlsub k\isactrlsub e\isactrlsub C\isactrlsub o\isactrlsub m\isactrlsub p\isactrlsub o\isactrlsub n\isactrlsub e\isactrlsub n\isactrlsub t\ {\isacharcolon}{\kern0pt}{\isacharcolon}{\kern0pt}\ {\isachardoublequoteopen}{\isacharprime}{\kern0pt}{\isasymalpha}\ {\isasymRightarrow}\ Boolean{\isachardoublequoteclose}\ {\isacharparenleft}{\kern0pt}{\isachardoublequoteopen}{\isacharparenleft}{\kern0pt}{\isacharunderscore}{\kern0pt}{\isacharparenright}{\kern0pt}{\isachardot}{\kern0pt}oclIsTypeOf{\isacharprime}{\kern0pt}{\isacharparenleft}{\kern0pt}BrakeComponent{\isacharprime}{\kern0pt}{\isacharparenright}{\kern0pt}{\isachardoublequoteclose}{\isacharparenright}{\kern0pt}}%
\SNIP{consts:OclIsTypeOfABSSensor-0}{%
\setisabellecontext{Brake{\isacharunderscore}{\kern0pt}System}%
\isakeywordONE{consts}\isamarkupfalse%
\ OclIsTypeOf\isactrlsub A\isactrlsub B\isactrlsub S\isactrlsub S\isactrlsub e\isactrlsub n\isactrlsub s\isactrlsub o\isactrlsub r\ {\isacharcolon}{\kern0pt}{\isacharcolon}{\kern0pt}\ {\isachardoublequoteopen}{\isacharprime}{\kern0pt}{\isasymalpha}\ {\isasymRightarrow}\ Boolean{\isachardoublequoteclose}\ {\isacharparenleft}{\kern0pt}{\isachardoublequoteopen}{\isacharparenleft}{\kern0pt}{\isacharunderscore}{\kern0pt}{\isacharparenright}{\kern0pt}{\isachardot}{\kern0pt}oclIsTypeOf{\isacharprime}{\kern0pt}{\isacharparenleft}{\kern0pt}ABSSensor{\isacharprime}{\kern0pt}{\isacharparenright}{\kern0pt}{\isachardoublequoteclose}{\isacharparenright}{\kern0pt}}%
\SNIP{consts:OclIsTypeOfBrakeCaliper-0}{%
\setisabellecontext{Brake{\isacharunderscore}{\kern0pt}System}%
\isakeywordONE{consts}\isamarkupfalse%
\ OclIsTypeOf\isactrlsub B\isactrlsub r\isactrlsub a\isactrlsub k\isactrlsub e\isactrlsub C\isactrlsub a\isactrlsub l\isactrlsub i\isactrlsub p\isactrlsub e\isactrlsub r\ {\isacharcolon}{\kern0pt}{\isacharcolon}{\kern0pt}\ {\isachardoublequoteopen}{\isacharprime}{\kern0pt}{\isasymalpha}\ {\isasymRightarrow}\ Boolean{\isachardoublequoteclose}\ {\isacharparenleft}{\kern0pt}{\isachardoublequoteopen}{\isacharparenleft}{\kern0pt}{\isacharunderscore}{\kern0pt}{\isacharparenright}{\kern0pt}{\isachardot}{\kern0pt}oclIsTypeOf{\isacharprime}{\kern0pt}{\isacharparenleft}{\kern0pt}BrakeCaliper{\isacharprime}{\kern0pt}{\isacharparenright}{\kern0pt}{\isachardoublequoteclose}{\isacharparenright}{\kern0pt}}%
\SNIP{consts:OclIsTypeOfBrakeHose-0}{%
\setisabellecontext{Brake{\isacharunderscore}{\kern0pt}System}%
\isakeywordONE{consts}\isamarkupfalse%
\ OclIsTypeOf\isactrlsub B\isactrlsub r\isactrlsub a\isactrlsub k\isactrlsub e\isactrlsub H\isactrlsub o\isactrlsub s\isactrlsub e\ {\isacharcolon}{\kern0pt}{\isacharcolon}{\kern0pt}\ {\isachardoublequoteopen}{\isacharprime}{\kern0pt}{\isasymalpha}\ {\isasymRightarrow}\ Boolean{\isachardoublequoteclose}\ {\isacharparenleft}{\kern0pt}{\isachardoublequoteopen}{\isacharparenleft}{\kern0pt}{\isacharunderscore}{\kern0pt}{\isacharparenright}{\kern0pt}{\isachardot}{\kern0pt}oclIsTypeOf{\isacharprime}{\kern0pt}{\isacharparenleft}{\kern0pt}BrakeHose{\isacharprime}{\kern0pt}{\isacharparenright}{\kern0pt}{\isachardoublequoteclose}{\isacharparenright}{\kern0pt}}%
\SNIP{consts:OclIsTypeOfBrakeDisk-0}{%
\setisabellecontext{Brake{\isacharunderscore}{\kern0pt}System}%
\isakeywordONE{consts}\isamarkupfalse%
\ OclIsTypeOf\isactrlsub B\isactrlsub r\isactrlsub a\isactrlsub k\isactrlsub e\isactrlsub D\isactrlsub i\isactrlsub s\isactrlsub k\ {\isacharcolon}{\kern0pt}{\isacharcolon}{\kern0pt}\ {\isachardoublequoteopen}{\isacharprime}{\kern0pt}{\isasymalpha}\ {\isasymRightarrow}\ Boolean{\isachardoublequoteclose}\ {\isacharparenleft}{\kern0pt}{\isachardoublequoteopen}{\isacharparenleft}{\kern0pt}{\isacharunderscore}{\kern0pt}{\isacharparenright}{\kern0pt}{\isachardot}{\kern0pt}oclIsTypeOf{\isacharprime}{\kern0pt}{\isacharparenleft}{\kern0pt}BrakeDisk{\isacharprime}{\kern0pt}{\isacharparenright}{\kern0pt}{\isachardoublequoteclose}{\isacharparenright}{\kern0pt}}%
\SNIP{consts:OclIsTypeOfBrakePad-0}{%
\setisabellecontext{Brake{\isacharunderscore}{\kern0pt}System}%
\isakeywordONE{consts}\isamarkupfalse%
\ OclIsTypeOf\isactrlsub B\isactrlsub r\isactrlsub a\isactrlsub k\isactrlsub e\isactrlsub P\isactrlsub a\isactrlsub d\ {\isacharcolon}{\kern0pt}{\isacharcolon}{\kern0pt}\ {\isachardoublequoteopen}{\isacharprime}{\kern0pt}{\isasymalpha}\ {\isasymRightarrow}\ Boolean{\isachardoublequoteclose}\ {\isacharparenleft}{\kern0pt}{\isachardoublequoteopen}{\isacharparenleft}{\kern0pt}{\isacharunderscore}{\kern0pt}{\isacharparenright}{\kern0pt}{\isachardot}{\kern0pt}oclIsTypeOf{\isacharprime}{\kern0pt}{\isacharparenleft}{\kern0pt}BrakePad{\isacharprime}{\kern0pt}{\isacharparenright}{\kern0pt}{\isachardoublequoteclose}{\isacharparenright}{\kern0pt}}%
\SNIP{consts:OclIsTypeOfCAD-Model-0}{%
\setisabellecontext{Brake{\isacharunderscore}{\kern0pt}System}%
\isakeywordONE{consts}\isamarkupfalse%
\ OclIsTypeOf\isactrlsub C\isactrlsub A\isactrlsub D\isactrlsub {\isacharunderscore}{\kern0pt}\isactrlsub M\isactrlsub o\isactrlsub d\isactrlsub e\isactrlsub l\ {\isacharcolon}{\kern0pt}{\isacharcolon}{\kern0pt}\ {\isachardoublequoteopen}{\isacharprime}{\kern0pt}{\isasymalpha}\ {\isasymRightarrow}\ Boolean{\isachardoublequoteclose}\ {\isacharparenleft}{\kern0pt}{\isachardoublequoteopen}{\isacharparenleft}{\kern0pt}{\isacharunderscore}{\kern0pt}{\isacharparenright}{\kern0pt}{\isachardot}{\kern0pt}oclIsTypeOf{\isacharprime}{\kern0pt}{\isacharparenleft}{\kern0pt}CAD{\isacharprime}{\kern0pt}{\isacharunderscore}{\kern0pt}Model{\isacharprime}{\kern0pt}{\isacharparenright}{\kern0pt}{\isachardoublequoteclose}{\isacharparenright}{\kern0pt}}%
\SNIP{consts:OclIsTypeOfNamespace-0}{%
\setisabellecontext{Brake{\isacharunderscore}{\kern0pt}System}%
\isakeywordONE{consts}\isamarkupfalse%
\ OclIsTypeOf\isactrlsub N\isactrlsub a\isactrlsub m\isactrlsub e\isactrlsub s\isactrlsub p\isactrlsub a\isactrlsub c\isactrlsub e\ {\isacharcolon}{\kern0pt}{\isacharcolon}{\kern0pt}\ {\isachardoublequoteopen}{\isacharprime}{\kern0pt}{\isasymalpha}\ {\isasymRightarrow}\ Boolean{\isachardoublequoteclose}\ {\isacharparenleft}{\kern0pt}{\isachardoublequoteopen}{\isacharparenleft}{\kern0pt}{\isacharunderscore}{\kern0pt}{\isacharparenright}{\kern0pt}{\isachardot}{\kern0pt}oclIsTypeOf{\isacharprime}{\kern0pt}{\isacharparenleft}{\kern0pt}Namespace{\isacharprime}{\kern0pt}{\isacharparenright}{\kern0pt}{\isachardoublequoteclose}{\isacharparenright}{\kern0pt}}%
\SNIP{consts:OclIsTypeOfParameter-0}{%
\setisabellecontext{Brake{\isacharunderscore}{\kern0pt}System}%
\isakeywordONE{consts}\isamarkupfalse%
\ OclIsTypeOf\isactrlsub P\isactrlsub a\isactrlsub r\isactrlsub a\isactrlsub m\isactrlsub e\isactrlsub t\isactrlsub e\isactrlsub r\ {\isacharcolon}{\kern0pt}{\isacharcolon}{\kern0pt}\ {\isachardoublequoteopen}{\isacharprime}{\kern0pt}{\isasymalpha}\ {\isasymRightarrow}\ Boolean{\isachardoublequoteclose}\ {\isacharparenleft}{\kern0pt}{\isachardoublequoteopen}{\isacharparenleft}{\kern0pt}{\isacharunderscore}{\kern0pt}{\isacharparenright}{\kern0pt}{\isachardot}{\kern0pt}oclIsTypeOf{\isacharprime}{\kern0pt}{\isacharparenleft}{\kern0pt}Parameter{\isacharprime}{\kern0pt}{\isacharparenright}{\kern0pt}{\isachardoublequoteclose}{\isacharparenright}{\kern0pt}}%
\SNIP{consts:OclIsTypeOfNumericParameter-0}{%
\setisabellecontext{Brake{\isacharunderscore}{\kern0pt}System}%
\isakeywordONE{consts}\isamarkupfalse%
\ OclIsTypeOf\isactrlsub N\isactrlsub u\isactrlsub m\isactrlsub e\isactrlsub r\isactrlsub i\isactrlsub c\isactrlsub P\isactrlsub a\isactrlsub r\isactrlsub a\isactrlsub m\isactrlsub e\isactrlsub t\isactrlsub e\isactrlsub r\ {\isacharcolon}{\kern0pt}{\isacharcolon}{\kern0pt}\ {\isachardoublequoteopen}{\isacharprime}{\kern0pt}{\isasymalpha}\ {\isasymRightarrow}\ Boolean{\isachardoublequoteclose}\ {\isacharparenleft}{\kern0pt}{\isachardoublequoteopen}{\isacharparenleft}{\kern0pt}{\isacharunderscore}{\kern0pt}{\isacharparenright}{\kern0pt}{\isachardot}{\kern0pt}oclIsTypeOf{\isacharprime}{\kern0pt}{\isacharparenleft}{\kern0pt}NumericParameter{\isacharprime}{\kern0pt}{\isacharparenright}{\kern0pt}{\isachardoublequoteclose}{\isacharparenright}{\kern0pt}}%
\SNIP{consts:OclIsTypeOfStringParameter-0}{%
\setisabellecontext{Brake{\isacharunderscore}{\kern0pt}System}%
\isakeywordONE{consts}\isamarkupfalse%
\ OclIsTypeOf\isactrlsub S\isactrlsub t\isactrlsub r\isactrlsub i\isactrlsub n\isactrlsub g\isactrlsub P\isactrlsub a\isactrlsub r\isactrlsub a\isactrlsub m\isactrlsub e\isactrlsub t\isactrlsub e\isactrlsub r\ {\isacharcolon}{\kern0pt}{\isacharcolon}{\kern0pt}\ {\isachardoublequoteopen}{\isacharprime}{\kern0pt}{\isasymalpha}\ {\isasymRightarrow}\ Boolean{\isachardoublequoteclose}\ {\isacharparenleft}{\kern0pt}{\isachardoublequoteopen}{\isacharparenleft}{\kern0pt}{\isacharunderscore}{\kern0pt}{\isacharparenright}{\kern0pt}{\isachardot}{\kern0pt}oclIsTypeOf{\isacharprime}{\kern0pt}{\isacharparenleft}{\kern0pt}StringParameter{\isacharprime}{\kern0pt}{\isacharparenright}{\kern0pt}{\isachardoublequoteclose}{\isacharparenright}{\kern0pt}}%
\SNIP{consts:OclIsTypeOfBooleanParameter-0}{%
\setisabellecontext{Brake{\isacharunderscore}{\kern0pt}System}%
\isakeywordONE{consts}\isamarkupfalse%
\ OclIsTypeOf\isactrlsub B\isactrlsub o\isactrlsub o\isactrlsub l\isactrlsub e\isactrlsub a\isactrlsub n\isactrlsub P\isactrlsub a\isactrlsub r\isactrlsub a\isactrlsub m\isactrlsub e\isactrlsub t\isactrlsub e\isactrlsub r\ {\isacharcolon}{\kern0pt}{\isacharcolon}{\kern0pt}\ {\isachardoublequoteopen}{\isacharprime}{\kern0pt}{\isasymalpha}\ {\isasymRightarrow}\ Boolean{\isachardoublequoteclose}\ {\isacharparenleft}{\kern0pt}{\isachardoublequoteopen}{\isacharparenleft}{\kern0pt}{\isacharunderscore}{\kern0pt}{\isacharparenright}{\kern0pt}{\isachardot}{\kern0pt}oclIsTypeOf{\isacharprime}{\kern0pt}{\isacharparenleft}{\kern0pt}BooleanParameter{\isacharprime}{\kern0pt}{\isacharparenright}{\kern0pt}{\isachardoublequoteclose}{\isacharparenright}{\kern0pt}}%
\SNIP{subsubsection:073666-0}{%
\setisabellecontext{Brake{\isacharunderscore}{\kern0pt}System}%
\isadelimdocument
\endisadelimdocument
\isatagdocument
Auxiliary Definitions\isamarkuptrue%
\endisatagdocument
\isadelimdocument
\endisadelimdocument
}%
\SNIP{overloading:OclIsTypeOfBrakeSystem-0}{%
\setisabellecontext{Brake{\isacharunderscore}{\kern0pt}System}%
\isakeywordONE{overloading}\isamarkupfalse%
\ OclIsTypeOf\isactrlsub B\isactrlsub r\isactrlsub a\isactrlsub k\isactrlsub e\isactrlsub S\isactrlsub y\isactrlsub s\isactrlsub t\isactrlsub e\isactrlsub m\ {\isasymequiv}\ {\isachardoublequoteopen}OclIsTypeOf\isactrlsub B\isactrlsub r\isactrlsub a\isactrlsub k\isactrlsub e\isactrlsub S\isactrlsub y\isactrlsub s\isactrlsub t\isactrlsub e\isactrlsub m\ {\isacharcolon}{\kern0pt}{\isacharcolon}{\kern0pt}\isanewline}%
\SNIP{overloading:OclIsTypeOfBrakeSystem-1}{%
\ \ BrakeSystem\ {\isasymRightarrow}\ Boolean{\isachardoublequoteclose}\isanewline}%
\SNIP{overloading:OclIsTypeOfBrakeSystem-2}{%
\isakeywordTWO{begin}}%
\SNIP{definition:OclIsTypeOfBrakeSystem-BrakeSystem-0}{%
\setisabellecontext{Brake{\isacharunderscore}{\kern0pt}System}%
\isakeywordONE{definition}\isamarkupfalse%
\ OclIsTypeOf\isactrlsub B\isactrlsub r\isactrlsub a\isactrlsub k\isactrlsub e\isactrlsub S\isactrlsub y\isactrlsub s\isactrlsub t\isactrlsub e\isactrlsub m{\isacharunderscore}{\kern0pt}BrakeSystem{\isacharbrackleft}{\kern0pt}code{\isacharunderscore}{\kern0pt}unfold{\isacharbrackright}{\kern0pt}{\isacharcolon}{\kern0pt}\isanewline}%
\SNIP{definition:OclIsTypeOfBrakeSystem-BrakeSystem-1}{%
\ \ \ \ \ \ {\isachardoublequoteopen}{\isacharparenleft}{\kern0pt}X{\isacharcolon}{\kern0pt}{\isacharcolon}{\kern0pt}BrakeSystem{\isacharparenright}{\kern0pt}\ {\isachardot}{\kern0pt}oclIsTypeOf{\isacharparenleft}{\kern0pt}BrakeSystem{\isacharparenright}{\kern0pt}\ {\isasymequiv}\ {\isacharparenleft}{\kern0pt}{\isasymlambda}\ {\isasymtau}\ {\isacharcolon}{\kern0pt}{\isacharcolon}{\kern0pt}\ {\isacharparenleft}{\kern0pt}{\isasymAA}\ st{\isacharparenright}{\kern0pt}{\isachardot}{\kern0pt}\isanewline}%
\SNIP{definition:OclIsTypeOfBrakeSystem-BrakeSystem-2}{%
\ \ \ \ \ \ \ \ \ \ \ \ \ \ case\ X\ {\isasymtau}\ of\isanewline}%
\SNIP{definition:OclIsTypeOfBrakeSystem-BrakeSystem-3}{%
\ \ \ \ \ \ \ \ \ \ \ \ \ \ \ \ {\isasymbottom}\ {\isasymRightarrow}\ invalid\ {\isasymtau}\ {\isacharbar}{\kern0pt}\isanewline}%
\SNIP{definition:OclIsTypeOfBrakeSystem-BrakeSystem-4}{%
\ \ \ \ \ \ \ \ \ \ \ \ \ \ \ \ {\isacharunderscore}{\kern0pt}\ {\isasymRightarrow}\ true\ {\isasymtau}{\isacharparenright}{\kern0pt}{\isachardoublequoteclose}}%
\SNIP{end:8dea1c-0}{%
\setisabellecontext{Brake{\isacharunderscore}{\kern0pt}System}%
\isakeywordTWO{end}\isamarkupfalse%
}%
\SNIP{overloading:OclIsTypeOfBrakeComponent-0}{%
\setisabellecontext{Brake{\isacharunderscore}{\kern0pt}System}%
\isakeywordONE{overloading}\isamarkupfalse%
\ OclIsTypeOf\isactrlsub B\isactrlsub r\isactrlsub a\isactrlsub k\isactrlsub e\isactrlsub C\isactrlsub o\isactrlsub m\isactrlsub p\isactrlsub o\isactrlsub n\isactrlsub e\isactrlsub n\isactrlsub t\ {\isasymequiv}\ {\isachardoublequoteopen}OclIsTypeOf\isactrlsub B\isactrlsub r\isactrlsub a\isactrlsub k\isactrlsub e\isactrlsub C\isactrlsub o\isactrlsub m\isactrlsub p\isactrlsub o\isactrlsub n\isactrlsub e\isactrlsub n\isactrlsub t\ {\isacharcolon}{\kern0pt}{\isacharcolon}{\kern0pt}\isanewline}%
\SNIP{overloading:OclIsTypeOfBrakeComponent-1}{%
\ \ BrakeComponent\ {\isasymRightarrow}\ Boolean{\isachardoublequoteclose}\isanewline}%
\SNIP{overloading:OclIsTypeOfBrakeComponent-2}{%
\isakeywordTWO{begin}}%
\SNIP{definition:OclIsTypeOfBrakeComponent-BrakeComponent-0}{%
\setisabellecontext{Brake{\isacharunderscore}{\kern0pt}System}%
\isakeywordONE{definition}\isamarkupfalse%
\ OclIsTypeOf\isactrlsub B\isactrlsub r\isactrlsub a\isactrlsub k\isactrlsub e\isactrlsub C\isactrlsub o\isactrlsub m\isactrlsub p\isactrlsub o\isactrlsub n\isactrlsub e\isactrlsub n\isactrlsub t{\isacharunderscore}{\kern0pt}BrakeComponent{\isacharbrackleft}{\kern0pt}code{\isacharunderscore}{\kern0pt}unfold{\isacharbrackright}{\kern0pt}{\isacharcolon}{\kern0pt}\isanewline}%
\SNIP{definition:OclIsTypeOfBrakeComponent-BrakeComponent-1}{%
\ \ \ \ \ \ {\isachardoublequoteopen}{\isacharparenleft}{\kern0pt}X{\isacharcolon}{\kern0pt}{\isacharcolon}{\kern0pt}BrakeComponent{\isacharparenright}{\kern0pt}\ {\isachardot}{\kern0pt}oclIsTypeOf{\isacharparenleft}{\kern0pt}BrakeComponent{\isacharparenright}{\kern0pt}\ {\isasymequiv}\ {\isacharparenleft}{\kern0pt}{\isasymlambda}\ {\isasymtau}\ {\isacharcolon}{\kern0pt}{\isacharcolon}{\kern0pt}\ {\isacharparenleft}{\kern0pt}{\isasymAA}\ st{\isacharparenright}{\kern0pt}{\isachardot}{\kern0pt}\isanewline}%
\SNIP{definition:OclIsTypeOfBrakeComponent-BrakeComponent-2}{%
\ \ \ \ \ \ \ \ \ \ \ \ \ \ case\ X\ {\isasymtau}\ of\isanewline}%
\SNIP{definition:OclIsTypeOfBrakeComponent-BrakeComponent-3}{%
\ \ \ \ \ \ \ \ \ \ \ \ \ \ \ \ {\isasymbottom}\ {\isasymRightarrow}\ invalid\ {\isasymtau}\ {\isacharbar}{\kern0pt}\isanewline}%
\SNIP{definition:OclIsTypeOfBrakeComponent-BrakeComponent-4}{%
\ \ \ \ \ \ \ \ \ \ \ \ \ \ \ \ {\isacharunderscore}{\kern0pt}\ {\isasymRightarrow}\ true\ {\isasymtau}{\isacharparenright}{\kern0pt}{\isachardoublequoteclose}}%
\SNIP{end:8dea1c-0}{%
\setisabellecontext{Brake{\isacharunderscore}{\kern0pt}System}%
\isakeywordTWO{end}\isamarkupfalse%
}%
\SNIP{overloading:OclIsTypeOfABSSensor-0}{%
\setisabellecontext{Brake{\isacharunderscore}{\kern0pt}System}%
\isakeywordONE{overloading}\isamarkupfalse%
\ OclIsTypeOf\isactrlsub A\isactrlsub B\isactrlsub S\isactrlsub S\isactrlsub e\isactrlsub n\isactrlsub s\isactrlsub o\isactrlsub r\ {\isasymequiv}\ {\isachardoublequoteopen}OclIsTypeOf\isactrlsub A\isactrlsub B\isactrlsub S\isactrlsub S\isactrlsub e\isactrlsub n\isactrlsub s\isactrlsub o\isactrlsub r\ {\isacharcolon}{\kern0pt}{\isacharcolon}{\kern0pt}\isanewline}%
\SNIP{overloading:OclIsTypeOfABSSensor-1}{%
\ \ ABSSensor\ {\isasymRightarrow}\ Boolean{\isachardoublequoteclose}\isanewline}%
\SNIP{overloading:OclIsTypeOfABSSensor-2}{%
\isakeywordTWO{begin}}%
\SNIP{definition:OclIsTypeOfABSSensor-ABSSensor-0}{%
\setisabellecontext{Brake{\isacharunderscore}{\kern0pt}System}%
\isakeywordONE{definition}\isamarkupfalse%
\ OclIsTypeOf\isactrlsub A\isactrlsub B\isactrlsub S\isactrlsub S\isactrlsub e\isactrlsub n\isactrlsub s\isactrlsub o\isactrlsub r{\isacharunderscore}{\kern0pt}ABSSensor{\isacharbrackleft}{\kern0pt}code{\isacharunderscore}{\kern0pt}unfold{\isacharbrackright}{\kern0pt}{\isacharcolon}{\kern0pt}\isanewline}%
\SNIP{definition:OclIsTypeOfABSSensor-ABSSensor-1}{%
\ \ \ \ \ \ {\isachardoublequoteopen}{\isacharparenleft}{\kern0pt}X{\isacharcolon}{\kern0pt}{\isacharcolon}{\kern0pt}ABSSensor{\isacharparenright}{\kern0pt}\ {\isachardot}{\kern0pt}oclIsTypeOf{\isacharparenleft}{\kern0pt}ABSSensor{\isacharparenright}{\kern0pt}\ {\isasymequiv}\ {\isacharparenleft}{\kern0pt}{\isasymlambda}\ {\isasymtau}\ {\isacharcolon}{\kern0pt}{\isacharcolon}{\kern0pt}\ {\isacharparenleft}{\kern0pt}{\isasymAA}\ st{\isacharparenright}{\kern0pt}{\isachardot}{\kern0pt}\isanewline}%
\SNIP{definition:OclIsTypeOfABSSensor-ABSSensor-2}{%
\ \ \ \ \ \ \ \ \ \ \ \ \ \ case\ X\ {\isasymtau}\ of\isanewline}%
\SNIP{definition:OclIsTypeOfABSSensor-ABSSensor-3}{%
\ \ \ \ \ \ \ \ \ \ \ \ \ \ \ \ {\isasymbottom}\ {\isasymRightarrow}\ invalid\ {\isasymtau}\ {\isacharbar}{\kern0pt}\isanewline}%
\SNIP{definition:OclIsTypeOfABSSensor-ABSSensor-4}{%
\ \ \ \ \ \ \ \ \ \ \ \ \ \ \ \ {\isacharunderscore}{\kern0pt}\ {\isasymRightarrow}\ true\ {\isasymtau}{\isacharparenright}{\kern0pt}{\isachardoublequoteclose}}%
\SNIP{end:8dea1c-0}{%
\setisabellecontext{Brake{\isacharunderscore}{\kern0pt}System}%
\isakeywordTWO{end}\isamarkupfalse%
}%
\SNIP{overloading:OclIsTypeOfBrakeCaliper-0}{%
\setisabellecontext{Brake{\isacharunderscore}{\kern0pt}System}%
\isakeywordONE{overloading}\isamarkupfalse%
\ OclIsTypeOf\isactrlsub B\isactrlsub r\isactrlsub a\isactrlsub k\isactrlsub e\isactrlsub C\isactrlsub a\isactrlsub l\isactrlsub i\isactrlsub p\isactrlsub e\isactrlsub r\ {\isasymequiv}\ {\isachardoublequoteopen}OclIsTypeOf\isactrlsub B\isactrlsub r\isactrlsub a\isactrlsub k\isactrlsub e\isactrlsub C\isactrlsub a\isactrlsub l\isactrlsub i\isactrlsub p\isactrlsub e\isactrlsub r\ {\isacharcolon}{\kern0pt}{\isacharcolon}{\kern0pt}\isanewline}%
\SNIP{overloading:OclIsTypeOfBrakeCaliper-1}{%
\ \ BrakeCaliper\ {\isasymRightarrow}\ Boolean{\isachardoublequoteclose}\isanewline}%
\SNIP{overloading:OclIsTypeOfBrakeCaliper-2}{%
\isakeywordTWO{begin}}%
\SNIP{definition:OclIsTypeOfBrakeCaliper-BrakeCaliper-0}{%
\setisabellecontext{Brake{\isacharunderscore}{\kern0pt}System}%
\isakeywordONE{definition}\isamarkupfalse%
\ OclIsTypeOf\isactrlsub B\isactrlsub r\isactrlsub a\isactrlsub k\isactrlsub e\isactrlsub C\isactrlsub a\isactrlsub l\isactrlsub i\isactrlsub p\isactrlsub e\isactrlsub r{\isacharunderscore}{\kern0pt}BrakeCaliper{\isacharbrackleft}{\kern0pt}code{\isacharunderscore}{\kern0pt}unfold{\isacharbrackright}{\kern0pt}{\isacharcolon}{\kern0pt}\isanewline}%
\SNIP{definition:OclIsTypeOfBrakeCaliper-BrakeCaliper-1}{%
\ \ \ \ \ \ {\isachardoublequoteopen}{\isacharparenleft}{\kern0pt}X{\isacharcolon}{\kern0pt}{\isacharcolon}{\kern0pt}BrakeCaliper{\isacharparenright}{\kern0pt}\ {\isachardot}{\kern0pt}oclIsTypeOf{\isacharparenleft}{\kern0pt}BrakeCaliper{\isacharparenright}{\kern0pt}\ {\isasymequiv}\ {\isacharparenleft}{\kern0pt}{\isasymlambda}\ {\isasymtau}\ {\isacharcolon}{\kern0pt}{\isacharcolon}{\kern0pt}\ {\isacharparenleft}{\kern0pt}{\isasymAA}\ st{\isacharparenright}{\kern0pt}{\isachardot}{\kern0pt}\isanewline}%
\SNIP{definition:OclIsTypeOfBrakeCaliper-BrakeCaliper-2}{%
\ \ \ \ \ \ \ \ \ \ \ \ \ \ case\ X\ {\isasymtau}\ of\isanewline}%
\SNIP{definition:OclIsTypeOfBrakeCaliper-BrakeCaliper-3}{%
\ \ \ \ \ \ \ \ \ \ \ \ \ \ \ \ {\isasymbottom}\ {\isasymRightarrow}\ invalid\ {\isasymtau}\ {\isacharbar}{\kern0pt}\isanewline}%
\SNIP{definition:OclIsTypeOfBrakeCaliper-BrakeCaliper-4}{%
\ \ \ \ \ \ \ \ \ \ \ \ \ \ \ \ {\isacharunderscore}{\kern0pt}\ {\isasymRightarrow}\ true\ {\isasymtau}{\isacharparenright}{\kern0pt}{\isachardoublequoteclose}}%
\SNIP{end:8dea1c-0}{%
\setisabellecontext{Brake{\isacharunderscore}{\kern0pt}System}%
\isakeywordTWO{end}\isamarkupfalse%
}%
\SNIP{overloading:OclIsTypeOfBrakeHose-0}{%
\setisabellecontext{Brake{\isacharunderscore}{\kern0pt}System}%
\isakeywordONE{overloading}\isamarkupfalse%
\ OclIsTypeOf\isactrlsub B\isactrlsub r\isactrlsub a\isactrlsub k\isactrlsub e\isactrlsub H\isactrlsub o\isactrlsub s\isactrlsub e\ {\isasymequiv}\ {\isachardoublequoteopen}OclIsTypeOf\isactrlsub B\isactrlsub r\isactrlsub a\isactrlsub k\isactrlsub e\isactrlsub H\isactrlsub o\isactrlsub s\isactrlsub e\ {\isacharcolon}{\kern0pt}{\isacharcolon}{\kern0pt}\isanewline}%
\SNIP{overloading:OclIsTypeOfBrakeHose-1}{%
\ \ BrakeHose\ {\isasymRightarrow}\ Boolean{\isachardoublequoteclose}\isanewline}%
\SNIP{overloading:OclIsTypeOfBrakeHose-2}{%
\isakeywordTWO{begin}}%
\SNIP{definition:OclIsTypeOfBrakeHose-BrakeHose-0}{%
\setisabellecontext{Brake{\isacharunderscore}{\kern0pt}System}%
\isakeywordONE{definition}\isamarkupfalse%
\ OclIsTypeOf\isactrlsub B\isactrlsub r\isactrlsub a\isactrlsub k\isactrlsub e\isactrlsub H\isactrlsub o\isactrlsub s\isactrlsub e{\isacharunderscore}{\kern0pt}BrakeHose{\isacharbrackleft}{\kern0pt}code{\isacharunderscore}{\kern0pt}unfold{\isacharbrackright}{\kern0pt}{\isacharcolon}{\kern0pt}\isanewline}%
\SNIP{definition:OclIsTypeOfBrakeHose-BrakeHose-1}{%
\ \ \ \ \ \ {\isachardoublequoteopen}{\isacharparenleft}{\kern0pt}X{\isacharcolon}{\kern0pt}{\isacharcolon}{\kern0pt}BrakeHose{\isacharparenright}{\kern0pt}\ {\isachardot}{\kern0pt}oclIsTypeOf{\isacharparenleft}{\kern0pt}BrakeHose{\isacharparenright}{\kern0pt}\ {\isasymequiv}\ {\isacharparenleft}{\kern0pt}{\isasymlambda}\ {\isasymtau}\ {\isacharcolon}{\kern0pt}{\isacharcolon}{\kern0pt}\ {\isacharparenleft}{\kern0pt}{\isasymAA}\ st{\isacharparenright}{\kern0pt}{\isachardot}{\kern0pt}\isanewline}%
\SNIP{definition:OclIsTypeOfBrakeHose-BrakeHose-2}{%
\ \ \ \ \ \ \ \ \ \ \ \ \ \ case\ X\ {\isasymtau}\ of\isanewline}%
\SNIP{definition:OclIsTypeOfBrakeHose-BrakeHose-3}{%
\ \ \ \ \ \ \ \ \ \ \ \ \ \ \ \ {\isasymbottom}\ {\isasymRightarrow}\ invalid\ {\isasymtau}\ {\isacharbar}{\kern0pt}\isanewline}%
\SNIP{definition:OclIsTypeOfBrakeHose-BrakeHose-4}{%
\ \ \ \ \ \ \ \ \ \ \ \ \ \ \ \ {\isacharunderscore}{\kern0pt}\ {\isasymRightarrow}\ true\ {\isasymtau}{\isacharparenright}{\kern0pt}{\isachardoublequoteclose}}%
\SNIP{end:8dea1c-0}{%
\setisabellecontext{Brake{\isacharunderscore}{\kern0pt}System}%
\isakeywordTWO{end}\isamarkupfalse%
}%
\SNIP{overloading:OclIsTypeOfBrakeDisk-0}{%
\setisabellecontext{Brake{\isacharunderscore}{\kern0pt}System}%
\isakeywordONE{overloading}\isamarkupfalse%
\ OclIsTypeOf\isactrlsub B\isactrlsub r\isactrlsub a\isactrlsub k\isactrlsub e\isactrlsub D\isactrlsub i\isactrlsub s\isactrlsub k\ {\isasymequiv}\ {\isachardoublequoteopen}OclIsTypeOf\isactrlsub B\isactrlsub r\isactrlsub a\isactrlsub k\isactrlsub e\isactrlsub D\isactrlsub i\isactrlsub s\isactrlsub k\ {\isacharcolon}{\kern0pt}{\isacharcolon}{\kern0pt}\isanewline}%
\SNIP{overloading:OclIsTypeOfBrakeDisk-1}{%
\ \ BrakeDisk\ {\isasymRightarrow}\ Boolean{\isachardoublequoteclose}\isanewline}%
\SNIP{overloading:OclIsTypeOfBrakeDisk-2}{%
\isakeywordTWO{begin}}%
\SNIP{definition:OclIsTypeOfBrakeDisk-BrakeDisk-0}{%
\setisabellecontext{Brake{\isacharunderscore}{\kern0pt}System}%
\isakeywordONE{definition}\isamarkupfalse%
\ OclIsTypeOf\isactrlsub B\isactrlsub r\isactrlsub a\isactrlsub k\isactrlsub e\isactrlsub D\isactrlsub i\isactrlsub s\isactrlsub k{\isacharunderscore}{\kern0pt}BrakeDisk{\isacharbrackleft}{\kern0pt}code{\isacharunderscore}{\kern0pt}unfold{\isacharbrackright}{\kern0pt}{\isacharcolon}{\kern0pt}\isanewline}%
\SNIP{definition:OclIsTypeOfBrakeDisk-BrakeDisk-1}{%
\ \ \ \ \ \ {\isachardoublequoteopen}{\isacharparenleft}{\kern0pt}X{\isacharcolon}{\kern0pt}{\isacharcolon}{\kern0pt}BrakeDisk{\isacharparenright}{\kern0pt}\ {\isachardot}{\kern0pt}oclIsTypeOf{\isacharparenleft}{\kern0pt}BrakeDisk{\isacharparenright}{\kern0pt}\ {\isasymequiv}\ {\isacharparenleft}{\kern0pt}{\isasymlambda}\ {\isasymtau}\ {\isacharcolon}{\kern0pt}{\isacharcolon}{\kern0pt}\ {\isacharparenleft}{\kern0pt}{\isasymAA}\ st{\isacharparenright}{\kern0pt}{\isachardot}{\kern0pt}\isanewline}%
\SNIP{definition:OclIsTypeOfBrakeDisk-BrakeDisk-2}{%
\ \ \ \ \ \ \ \ \ \ \ \ \ \ case\ X\ {\isasymtau}\ of\isanewline}%
\SNIP{definition:OclIsTypeOfBrakeDisk-BrakeDisk-3}{%
\ \ \ \ \ \ \ \ \ \ \ \ \ \ \ \ {\isasymbottom}\ {\isasymRightarrow}\ invalid\ {\isasymtau}\ {\isacharbar}{\kern0pt}\isanewline}%
\SNIP{definition:OclIsTypeOfBrakeDisk-BrakeDisk-4}{%
\ \ \ \ \ \ \ \ \ \ \ \ \ \ \ \ {\isacharunderscore}{\kern0pt}\ {\isasymRightarrow}\ true\ {\isasymtau}{\isacharparenright}{\kern0pt}{\isachardoublequoteclose}}%
\SNIP{end:8dea1c-0}{%
\setisabellecontext{Brake{\isacharunderscore}{\kern0pt}System}%
\isakeywordTWO{end}\isamarkupfalse%
}%
\SNIP{overloading:OclIsTypeOfBrakePad-0}{%
\setisabellecontext{Brake{\isacharunderscore}{\kern0pt}System}%
\isakeywordONE{overloading}\isamarkupfalse%
\ OclIsTypeOf\isactrlsub B\isactrlsub r\isactrlsub a\isactrlsub k\isactrlsub e\isactrlsub P\isactrlsub a\isactrlsub d\ {\isasymequiv}\ {\isachardoublequoteopen}OclIsTypeOf\isactrlsub B\isactrlsub r\isactrlsub a\isactrlsub k\isactrlsub e\isactrlsub P\isactrlsub a\isactrlsub d\ {\isacharcolon}{\kern0pt}{\isacharcolon}{\kern0pt}\isanewline}%
\SNIP{overloading:OclIsTypeOfBrakePad-1}{%
\ \ BrakePad\ {\isasymRightarrow}\ Boolean{\isachardoublequoteclose}\isanewline}%
\SNIP{overloading:OclIsTypeOfBrakePad-2}{%
\isakeywordTWO{begin}}%
\SNIP{definition:OclIsTypeOfBrakePad-BrakePad-0}{%
\setisabellecontext{Brake{\isacharunderscore}{\kern0pt}System}%
\isakeywordONE{definition}\isamarkupfalse%
\ OclIsTypeOf\isactrlsub B\isactrlsub r\isactrlsub a\isactrlsub k\isactrlsub e\isactrlsub P\isactrlsub a\isactrlsub d{\isacharunderscore}{\kern0pt}BrakePad{\isacharbrackleft}{\kern0pt}code{\isacharunderscore}{\kern0pt}unfold{\isacharbrackright}{\kern0pt}{\isacharcolon}{\kern0pt}\isanewline}%
\SNIP{definition:OclIsTypeOfBrakePad-BrakePad-1}{%
\ \ \ \ \ \ {\isachardoublequoteopen}{\isacharparenleft}{\kern0pt}X{\isacharcolon}{\kern0pt}{\isacharcolon}{\kern0pt}BrakePad{\isacharparenright}{\kern0pt}\ {\isachardot}{\kern0pt}oclIsTypeOf{\isacharparenleft}{\kern0pt}BrakePad{\isacharparenright}{\kern0pt}\ {\isasymequiv}\ {\isacharparenleft}{\kern0pt}{\isasymlambda}\ {\isasymtau}\ {\isacharcolon}{\kern0pt}{\isacharcolon}{\kern0pt}\ {\isacharparenleft}{\kern0pt}{\isasymAA}\ st{\isacharparenright}{\kern0pt}{\isachardot}{\kern0pt}\isanewline}%
\SNIP{definition:OclIsTypeOfBrakePad-BrakePad-2}{%
\ \ \ \ \ \ \ \ \ \ \ \ \ \ case\ X\ {\isasymtau}\ of\isanewline}%
\SNIP{definition:OclIsTypeOfBrakePad-BrakePad-3}{%
\ \ \ \ \ \ \ \ \ \ \ \ \ \ \ \ {\isasymbottom}\ {\isasymRightarrow}\ invalid\ {\isasymtau}\ {\isacharbar}{\kern0pt}\isanewline}%
\SNIP{definition:OclIsTypeOfBrakePad-BrakePad-4}{%
\ \ \ \ \ \ \ \ \ \ \ \ \ \ \ \ {\isacharunderscore}{\kern0pt}\ {\isasymRightarrow}\ true\ {\isasymtau}{\isacharparenright}{\kern0pt}{\isachardoublequoteclose}}%
\SNIP{end:8dea1c-0}{%
\setisabellecontext{Brake{\isacharunderscore}{\kern0pt}System}%
\isakeywordTWO{end}\isamarkupfalse%
}%
\SNIP{overloading:OclIsTypeOfCAD-Model-0}{%
\setisabellecontext{Brake{\isacharunderscore}{\kern0pt}System}%
\isakeywordONE{overloading}\isamarkupfalse%
\ OclIsTypeOf\isactrlsub C\isactrlsub A\isactrlsub D\isactrlsub {\isacharunderscore}{\kern0pt}\isactrlsub M\isactrlsub o\isactrlsub d\isactrlsub e\isactrlsub l\ {\isasymequiv}\ {\isachardoublequoteopen}OclIsTypeOf\isactrlsub C\isactrlsub A\isactrlsub D\isactrlsub {\isacharunderscore}{\kern0pt}\isactrlsub M\isactrlsub o\isactrlsub d\isactrlsub e\isactrlsub l\ {\isacharcolon}{\kern0pt}{\isacharcolon}{\kern0pt}\isanewline}%
\SNIP{overloading:OclIsTypeOfCAD-Model-1}{%
\ \ CAD{\isacharunderscore}{\kern0pt}Model\ {\isasymRightarrow}\ Boolean{\isachardoublequoteclose}\isanewline}%
\SNIP{overloading:OclIsTypeOfCAD-Model-2}{%
\isakeywordTWO{begin}}%
\SNIP{definition:OclIsTypeOfCAD-Model-CAD-Model-0}{%
\setisabellecontext{Brake{\isacharunderscore}{\kern0pt}System}%
\isakeywordONE{definition}\isamarkupfalse%
\ OclIsTypeOf\isactrlsub C\isactrlsub A\isactrlsub D\isactrlsub {\isacharunderscore}{\kern0pt}\isactrlsub M\isactrlsub o\isactrlsub d\isactrlsub e\isactrlsub l{\isacharunderscore}{\kern0pt}CAD{\isacharunderscore}{\kern0pt}Model{\isacharbrackleft}{\kern0pt}code{\isacharunderscore}{\kern0pt}unfold{\isacharbrackright}{\kern0pt}{\isacharcolon}{\kern0pt}\isanewline}%
\SNIP{definition:OclIsTypeOfCAD-Model-CAD-Model-1}{%
\ \ \ \ \ \ {\isachardoublequoteopen}{\isacharparenleft}{\kern0pt}X{\isacharcolon}{\kern0pt}{\isacharcolon}{\kern0pt}CAD{\isacharunderscore}{\kern0pt}Model{\isacharparenright}{\kern0pt}\ {\isachardot}{\kern0pt}oclIsTypeOf{\isacharparenleft}{\kern0pt}CAD{\isacharunderscore}{\kern0pt}Model{\isacharparenright}{\kern0pt}\ {\isasymequiv}\ {\isacharparenleft}{\kern0pt}{\isasymlambda}\ {\isasymtau}\ {\isacharcolon}{\kern0pt}{\isacharcolon}{\kern0pt}\ {\isacharparenleft}{\kern0pt}{\isasymAA}\ st{\isacharparenright}{\kern0pt}{\isachardot}{\kern0pt}\isanewline}%
\SNIP{definition:OclIsTypeOfCAD-Model-CAD-Model-2}{%
\ \ \ \ \ \ \ \ \ \ \ \ \ \ case\ X\ {\isasymtau}\ of\isanewline}%
\SNIP{definition:OclIsTypeOfCAD-Model-CAD-Model-3}{%
\ \ \ \ \ \ \ \ \ \ \ \ \ \ \ \ {\isasymbottom}\ {\isasymRightarrow}\ invalid\ {\isasymtau}\ {\isacharbar}{\kern0pt}\isanewline}%
\SNIP{definition:OclIsTypeOfCAD-Model-CAD-Model-4}{%
\ \ \ \ \ \ \ \ \ \ \ \ \ \ \ \ {\isacharunderscore}{\kern0pt}\ {\isasymRightarrow}\ true\ {\isasymtau}{\isacharparenright}{\kern0pt}{\isachardoublequoteclose}}%
\SNIP{end:8dea1c-0}{%
\setisabellecontext{Brake{\isacharunderscore}{\kern0pt}System}%
\isakeywordTWO{end}\isamarkupfalse%
}%
\SNIP{overloading:OclIsTypeOfNamespace-0}{%
\setisabellecontext{Brake{\isacharunderscore}{\kern0pt}System}%
\isakeywordONE{overloading}\isamarkupfalse%
\ OclIsTypeOf\isactrlsub N\isactrlsub a\isactrlsub m\isactrlsub e\isactrlsub s\isactrlsub p\isactrlsub a\isactrlsub c\isactrlsub e\ {\isasymequiv}\ {\isachardoublequoteopen}OclIsTypeOf\isactrlsub N\isactrlsub a\isactrlsub m\isactrlsub e\isactrlsub s\isactrlsub p\isactrlsub a\isactrlsub c\isactrlsub e\ {\isacharcolon}{\kern0pt}{\isacharcolon}{\kern0pt}\isanewline}%
\SNIP{overloading:OclIsTypeOfNamespace-1}{%
\ \ Namespace\ {\isasymRightarrow}\ Boolean{\isachardoublequoteclose}\isanewline}%
\SNIP{overloading:OclIsTypeOfNamespace-2}{%
\isakeywordTWO{begin}}%
\SNIP{definition:OclIsTypeOfNamespace-Namespace-0}{%
\setisabellecontext{Brake{\isacharunderscore}{\kern0pt}System}%
\isakeywordONE{definition}\isamarkupfalse%
\ OclIsTypeOf\isactrlsub N\isactrlsub a\isactrlsub m\isactrlsub e\isactrlsub s\isactrlsub p\isactrlsub a\isactrlsub c\isactrlsub e{\isacharunderscore}{\kern0pt}Namespace{\isacharbrackleft}{\kern0pt}code{\isacharunderscore}{\kern0pt}unfold{\isacharbrackright}{\kern0pt}{\isacharcolon}{\kern0pt}\isanewline}%
\SNIP{definition:OclIsTypeOfNamespace-Namespace-1}{%
\ \ \ \ \ \ {\isachardoublequoteopen}{\isacharparenleft}{\kern0pt}X{\isacharcolon}{\kern0pt}{\isacharcolon}{\kern0pt}Namespace{\isacharparenright}{\kern0pt}\ {\isachardot}{\kern0pt}oclIsTypeOf{\isacharparenleft}{\kern0pt}Namespace{\isacharparenright}{\kern0pt}\ {\isasymequiv}\ {\isacharparenleft}{\kern0pt}{\isasymlambda}\ {\isasymtau}\ {\isacharcolon}{\kern0pt}{\isacharcolon}{\kern0pt}\ {\isacharparenleft}{\kern0pt}{\isasymAA}\ st{\isacharparenright}{\kern0pt}{\isachardot}{\kern0pt}\isanewline}%
\SNIP{definition:OclIsTypeOfNamespace-Namespace-2}{%
\ \ \ \ \ \ \ \ \ \ \ \ \ \ case\ X\ {\isasymtau}\ of\isanewline}%
\SNIP{definition:OclIsTypeOfNamespace-Namespace-3}{%
\ \ \ \ \ \ \ \ \ \ \ \ \ \ \ \ {\isasymbottom}\ {\isasymRightarrow}\ invalid\ {\isasymtau}\ {\isacharbar}{\kern0pt}\isanewline}%
\SNIP{definition:OclIsTypeOfNamespace-Namespace-4}{%
\ \ \ \ \ \ \ \ \ \ \ \ \ \ \ \ {\isacharunderscore}{\kern0pt}\ {\isasymRightarrow}\ true\ {\isasymtau}{\isacharparenright}{\kern0pt}{\isachardoublequoteclose}}%
\SNIP{end:8dea1c-0}{%
\setisabellecontext{Brake{\isacharunderscore}{\kern0pt}System}%
\isakeywordTWO{end}\isamarkupfalse%
}%
\SNIP{overloading:OclIsTypeOfParameter-0}{%
\setisabellecontext{Brake{\isacharunderscore}{\kern0pt}System}%
\isakeywordONE{overloading}\isamarkupfalse%
\ OclIsTypeOf\isactrlsub P\isactrlsub a\isactrlsub r\isactrlsub a\isactrlsub m\isactrlsub e\isactrlsub t\isactrlsub e\isactrlsub r\ {\isasymequiv}\ {\isachardoublequoteopen}OclIsTypeOf\isactrlsub P\isactrlsub a\isactrlsub r\isactrlsub a\isactrlsub m\isactrlsub e\isactrlsub t\isactrlsub e\isactrlsub r\ {\isacharcolon}{\kern0pt}{\isacharcolon}{\kern0pt}\isanewline}%
\SNIP{overloading:OclIsTypeOfParameter-1}{%
\ \ Parameter\ {\isasymRightarrow}\ Boolean{\isachardoublequoteclose}\isanewline}%
\SNIP{overloading:OclIsTypeOfParameter-2}{%
\isakeywordTWO{begin}}%
\SNIP{definition:OclIsTypeOfParameter-Parameter-0}{%
\setisabellecontext{Brake{\isacharunderscore}{\kern0pt}System}%
\isakeywordONE{definition}\isamarkupfalse%
\ OclIsTypeOf\isactrlsub P\isactrlsub a\isactrlsub r\isactrlsub a\isactrlsub m\isactrlsub e\isactrlsub t\isactrlsub e\isactrlsub r{\isacharunderscore}{\kern0pt}Parameter{\isacharbrackleft}{\kern0pt}code{\isacharunderscore}{\kern0pt}unfold{\isacharbrackright}{\kern0pt}{\isacharcolon}{\kern0pt}\isanewline}%
\SNIP{definition:OclIsTypeOfParameter-Parameter-1}{%
\ \ \ \ \ \ {\isachardoublequoteopen}{\isacharparenleft}{\kern0pt}X{\isacharcolon}{\kern0pt}{\isacharcolon}{\kern0pt}Parameter{\isacharparenright}{\kern0pt}\ {\isachardot}{\kern0pt}oclIsTypeOf{\isacharparenleft}{\kern0pt}Parameter{\isacharparenright}{\kern0pt}\ {\isasymequiv}\ {\isacharparenleft}{\kern0pt}{\isasymlambda}\ {\isasymtau}\ {\isacharcolon}{\kern0pt}{\isacharcolon}{\kern0pt}\ {\isacharparenleft}{\kern0pt}{\isasymAA}\ st{\isacharparenright}{\kern0pt}{\isachardot}{\kern0pt}\isanewline}%
\SNIP{definition:OclIsTypeOfParameter-Parameter-2}{%
\ \ \ \ \ \ \ \ \ \ \ \ \ \ case\ X\ {\isasymtau}\ of\isanewline}%
\SNIP{definition:OclIsTypeOfParameter-Parameter-3}{%
\ \ \ \ \ \ \ \ \ \ \ \ \ \ \ \ {\isasymbottom}\ {\isasymRightarrow}\ invalid\ {\isasymtau}\ {\isacharbar}{\kern0pt}\isanewline}%
\SNIP{definition:OclIsTypeOfParameter-Parameter-4}{%
\ \ \ \ \ \ \ \ \ \ \ \ \ \ \ \ {\isacharunderscore}{\kern0pt}\ {\isasymRightarrow}\ true\ {\isasymtau}{\isacharparenright}{\kern0pt}{\isachardoublequoteclose}}%
\SNIP{end:8dea1c-0}{%
\setisabellecontext{Brake{\isacharunderscore}{\kern0pt}System}%
\isakeywordTWO{end}\isamarkupfalse%
}%
\SNIP{overloading:OclIsTypeOfNumericParameter-0}{%
\setisabellecontext{Brake{\isacharunderscore}{\kern0pt}System}%
\isakeywordONE{overloading}\isamarkupfalse%
\ OclIsTypeOf\isactrlsub N\isactrlsub u\isactrlsub m\isactrlsub e\isactrlsub r\isactrlsub i\isactrlsub c\isactrlsub P\isactrlsub a\isactrlsub r\isactrlsub a\isactrlsub m\isactrlsub e\isactrlsub t\isactrlsub e\isactrlsub r\ {\isasymequiv}\ {\isachardoublequoteopen}OclIsTypeOf\isactrlsub N\isactrlsub u\isactrlsub m\isactrlsub e\isactrlsub r\isactrlsub i\isactrlsub c\isactrlsub P\isactrlsub a\isactrlsub r\isactrlsub a\isactrlsub m\isactrlsub e\isactrlsub t\isactrlsub e\isactrlsub r\ {\isacharcolon}{\kern0pt}{\isacharcolon}{\kern0pt}\isanewline}%
\SNIP{overloading:OclIsTypeOfNumericParameter-1}{%
\ \ NumericParameter\ {\isasymRightarrow}\ Boolean{\isachardoublequoteclose}\isanewline}%
\SNIP{overloading:OclIsTypeOfNumericParameter-2}{%
\isakeywordTWO{begin}}%
\SNIP{definition:OclIsTypeOfNumericParameter-NumericParameter-0}{%
\setisabellecontext{Brake{\isacharunderscore}{\kern0pt}System}%
\isakeywordONE{definition}\isamarkupfalse%
\ OclIsTypeOf\isactrlsub N\isactrlsub u\isactrlsub m\isactrlsub e\isactrlsub r\isactrlsub i\isactrlsub c\isactrlsub P\isactrlsub a\isactrlsub r\isactrlsub a\isactrlsub m\isactrlsub e\isactrlsub t\isactrlsub e\isactrlsub r{\isacharunderscore}{\kern0pt}NumericParameter{\isacharbrackleft}{\kern0pt}code{\isacharunderscore}{\kern0pt}unfold{\isacharbrackright}{\kern0pt}{\isacharcolon}{\kern0pt}\isanewline}%
\SNIP{definition:OclIsTypeOfNumericParameter-NumericParameter-1}{%
\ \ \ \ \ \ {\isachardoublequoteopen}{\isacharparenleft}{\kern0pt}X{\isacharcolon}{\kern0pt}{\isacharcolon}{\kern0pt}NumericParameter{\isacharparenright}{\kern0pt}\ {\isachardot}{\kern0pt}oclIsTypeOf{\isacharparenleft}{\kern0pt}NumericParameter{\isacharparenright}{\kern0pt}\ {\isasymequiv}\ {\isacharparenleft}{\kern0pt}{\isasymlambda}\ {\isasymtau}\ {\isacharcolon}{\kern0pt}{\isacharcolon}{\kern0pt}\ {\isacharparenleft}{\kern0pt}{\isasymAA}\ st{\isacharparenright}{\kern0pt}{\isachardot}{\kern0pt}\isanewline}%
\SNIP{definition:OclIsTypeOfNumericParameter-NumericParameter-2}{%
\ \ \ \ \ \ \ \ \ \ \ \ \ \ case\ X\ {\isasymtau}\ of\isanewline}%
\SNIP{definition:OclIsTypeOfNumericParameter-NumericParameter-3}{%
\ \ \ \ \ \ \ \ \ \ \ \ \ \ \ \ {\isasymbottom}\ {\isasymRightarrow}\ invalid\ {\isasymtau}\ {\isacharbar}{\kern0pt}\isanewline}%
\SNIP{definition:OclIsTypeOfNumericParameter-NumericParameter-4}{%
\ \ \ \ \ \ \ \ \ \ \ \ \ \ \ \ {\isacharunderscore}{\kern0pt}\ {\isasymRightarrow}\ true\ {\isasymtau}{\isacharparenright}{\kern0pt}{\isachardoublequoteclose}}%
\SNIP{end:8dea1c-0}{%
\setisabellecontext{Brake{\isacharunderscore}{\kern0pt}System}%
\isakeywordTWO{end}\isamarkupfalse%
}%
\SNIP{overloading:OclIsTypeOfStringParameter-0}{%
\setisabellecontext{Brake{\isacharunderscore}{\kern0pt}System}%
\isakeywordONE{overloading}\isamarkupfalse%
\ OclIsTypeOf\isactrlsub S\isactrlsub t\isactrlsub r\isactrlsub i\isactrlsub n\isactrlsub g\isactrlsub P\isactrlsub a\isactrlsub r\isactrlsub a\isactrlsub m\isactrlsub e\isactrlsub t\isactrlsub e\isactrlsub r\ {\isasymequiv}\ {\isachardoublequoteopen}OclIsTypeOf\isactrlsub S\isactrlsub t\isactrlsub r\isactrlsub i\isactrlsub n\isactrlsub g\isactrlsub P\isactrlsub a\isactrlsub r\isactrlsub a\isactrlsub m\isactrlsub e\isactrlsub t\isactrlsub e\isactrlsub r\ {\isacharcolon}{\kern0pt}{\isacharcolon}{\kern0pt}\isanewline}%
\SNIP{overloading:OclIsTypeOfStringParameter-1}{%
\ \ StringParameter\ {\isasymRightarrow}\ Boolean{\isachardoublequoteclose}\isanewline}%
\SNIP{overloading:OclIsTypeOfStringParameter-2}{%
\isakeywordTWO{begin}}%
\SNIP{definition:OclIsTypeOfStringParameter-StringParameter-0}{%
\setisabellecontext{Brake{\isacharunderscore}{\kern0pt}System}%
\isakeywordONE{definition}\isamarkupfalse%
\ OclIsTypeOf\isactrlsub S\isactrlsub t\isactrlsub r\isactrlsub i\isactrlsub n\isactrlsub g\isactrlsub P\isactrlsub a\isactrlsub r\isactrlsub a\isactrlsub m\isactrlsub e\isactrlsub t\isactrlsub e\isactrlsub r{\isacharunderscore}{\kern0pt}StringParameter{\isacharbrackleft}{\kern0pt}code{\isacharunderscore}{\kern0pt}unfold{\isacharbrackright}{\kern0pt}{\isacharcolon}{\kern0pt}\isanewline}%
\SNIP{definition:OclIsTypeOfStringParameter-StringParameter-1}{%
\ \ \ \ \ \ {\isachardoublequoteopen}{\isacharparenleft}{\kern0pt}X{\isacharcolon}{\kern0pt}{\isacharcolon}{\kern0pt}StringParameter{\isacharparenright}{\kern0pt}\ {\isachardot}{\kern0pt}oclIsTypeOf{\isacharparenleft}{\kern0pt}StringParameter{\isacharparenright}{\kern0pt}\ {\isasymequiv}\ {\isacharparenleft}{\kern0pt}{\isasymlambda}\ {\isasymtau}\ {\isacharcolon}{\kern0pt}{\isacharcolon}{\kern0pt}\ {\isacharparenleft}{\kern0pt}{\isasymAA}\ st{\isacharparenright}{\kern0pt}{\isachardot}{\kern0pt}\isanewline}%
\SNIP{definition:OclIsTypeOfStringParameter-StringParameter-2}{%
\ \ \ \ \ \ \ \ \ \ \ \ \ \ case\ X\ {\isasymtau}\ of\isanewline}%
\SNIP{definition:OclIsTypeOfStringParameter-StringParameter-3}{%
\ \ \ \ \ \ \ \ \ \ \ \ \ \ \ \ {\isasymbottom}\ {\isasymRightarrow}\ invalid\ {\isasymtau}\ {\isacharbar}{\kern0pt}\isanewline}%
\SNIP{definition:OclIsTypeOfStringParameter-StringParameter-4}{%
\ \ \ \ \ \ \ \ \ \ \ \ \ \ \ \ {\isacharunderscore}{\kern0pt}\ {\isasymRightarrow}\ true\ {\isasymtau}{\isacharparenright}{\kern0pt}{\isachardoublequoteclose}}%
\SNIP{end:8dea1c-0}{%
\setisabellecontext{Brake{\isacharunderscore}{\kern0pt}System}%
\isakeywordTWO{end}\isamarkupfalse%
}%
\SNIP{overloading:OclIsTypeOfBooleanParameter-0}{%
\setisabellecontext{Brake{\isacharunderscore}{\kern0pt}System}%
\isakeywordONE{overloading}\isamarkupfalse%
\ OclIsTypeOf\isactrlsub B\isactrlsub o\isactrlsub o\isactrlsub l\isactrlsub e\isactrlsub a\isactrlsub n\isactrlsub P\isactrlsub a\isactrlsub r\isactrlsub a\isactrlsub m\isactrlsub e\isactrlsub t\isactrlsub e\isactrlsub r\ {\isasymequiv}\ {\isachardoublequoteopen}OclIsTypeOf\isactrlsub B\isactrlsub o\isactrlsub o\isactrlsub l\isactrlsub e\isactrlsub a\isactrlsub n\isactrlsub P\isactrlsub a\isactrlsub r\isactrlsub a\isactrlsub m\isactrlsub e\isactrlsub t\isactrlsub e\isactrlsub r\ {\isacharcolon}{\kern0pt}{\isacharcolon}{\kern0pt}\isanewline}%
\SNIP{overloading:OclIsTypeOfBooleanParameter-1}{%
\ \ BooleanParameter\ {\isasymRightarrow}\ Boolean{\isachardoublequoteclose}\isanewline}%
\SNIP{overloading:OclIsTypeOfBooleanParameter-2}{%
\isakeywordTWO{begin}}%
\SNIP{definition:OclIsTypeOfBooleanParameter-BooleanParameter-0}{%
\setisabellecontext{Brake{\isacharunderscore}{\kern0pt}System}%
\isakeywordONE{definition}\isamarkupfalse%
\ OclIsTypeOf\isactrlsub B\isactrlsub o\isactrlsub o\isactrlsub l\isactrlsub e\isactrlsub a\isactrlsub n\isactrlsub P\isactrlsub a\isactrlsub r\isactrlsub a\isactrlsub m\isactrlsub e\isactrlsub t\isactrlsub e\isactrlsub r{\isacharunderscore}{\kern0pt}BooleanParameter{\isacharbrackleft}{\kern0pt}code{\isacharunderscore}{\kern0pt}unfold{\isacharbrackright}{\kern0pt}{\isacharcolon}{\kern0pt}\isanewline}%
\SNIP{definition:OclIsTypeOfBooleanParameter-BooleanParameter-1}{%
\ \ \ \ \ \ {\isachardoublequoteopen}{\isacharparenleft}{\kern0pt}X{\isacharcolon}{\kern0pt}{\isacharcolon}{\kern0pt}BooleanParameter{\isacharparenright}{\kern0pt}\ {\isachardot}{\kern0pt}oclIsTypeOf{\isacharparenleft}{\kern0pt}BooleanParameter{\isacharparenright}{\kern0pt}\ {\isasymequiv}\ {\isacharparenleft}{\kern0pt}{\isasymlambda}\ {\isasymtau}\ {\isacharcolon}{\kern0pt}{\isacharcolon}{\kern0pt}\ {\isacharparenleft}{\kern0pt}{\isasymAA}\ st{\isacharparenright}{\kern0pt}{\isachardot}{\kern0pt}\isanewline}%
\SNIP{definition:OclIsTypeOfBooleanParameter-BooleanParameter-2}{%
\ \ \ \ \ \ \ \ \ \ \ \ \ \ case\ X\ {\isasymtau}\ of\isanewline}%
\SNIP{definition:OclIsTypeOfBooleanParameter-BooleanParameter-3}{%
\ \ \ \ \ \ \ \ \ \ \ \ \ \ \ \ {\isasymbottom}\ {\isasymRightarrow}\ invalid\ {\isasymtau}\ {\isacharbar}{\kern0pt}\isanewline}%
\SNIP{definition:OclIsTypeOfBooleanParameter-BooleanParameter-4}{%
\ \ \ \ \ \ \ \ \ \ \ \ \ \ \ \ {\isacharunderscore}{\kern0pt}\ {\isasymRightarrow}\ true\ {\isasymtau}{\isacharparenright}{\kern0pt}{\isachardoublequoteclose}}%
\SNIP{end:8dea1c-0}{%
\setisabellecontext{Brake{\isacharunderscore}{\kern0pt}System}%
\isakeywordTWO{end}\isamarkupfalse%
}%
\SNIP{overloading:OclIsTypeOfBrakeComponent-0}{%
\setisabellecontext{Brake{\isacharunderscore}{\kern0pt}System}%
\isakeywordONE{overloading}\isamarkupfalse%
\ OclIsTypeOf\isactrlsub B\isactrlsub r\isactrlsub a\isactrlsub k\isactrlsub e\isactrlsub C\isactrlsub o\isactrlsub m\isactrlsub p\isactrlsub o\isactrlsub n\isactrlsub e\isactrlsub n\isactrlsub t\ {\isasymequiv}\ {\isachardoublequoteopen}OclIsTypeOf\isactrlsub B\isactrlsub r\isactrlsub a\isactrlsub k\isactrlsub e\isactrlsub C\isactrlsub o\isactrlsub m\isactrlsub p\isactrlsub o\isactrlsub n\isactrlsub e\isactrlsub n\isactrlsub t\ {\isacharcolon}{\kern0pt}{\isacharcolon}{\kern0pt}\isanewline}%
\SNIP{overloading:OclIsTypeOfBrakeComponent-1}{%
\ \ ABSSensor\ {\isasymRightarrow}\ Boolean{\isachardoublequoteclose}\isanewline}%
\SNIP{overloading:OclIsTypeOfBrakeComponent-2}{%
\isakeywordTWO{begin}}%
\SNIP{definition:OclIsTypeOfBrakeComponent-ABSSensor-0}{%
\setisabellecontext{Brake{\isacharunderscore}{\kern0pt}System}%
\isakeywordONE{definition}\isamarkupfalse%
\ OclIsTypeOf\isactrlsub B\isactrlsub r\isactrlsub a\isactrlsub k\isactrlsub e\isactrlsub C\isactrlsub o\isactrlsub m\isactrlsub p\isactrlsub o\isactrlsub n\isactrlsub e\isactrlsub n\isactrlsub t{\isacharunderscore}{\kern0pt}ABSSensor{\isacharbrackleft}{\kern0pt}code{\isacharunderscore}{\kern0pt}unfold{\isacharbrackright}{\kern0pt}{\isacharcolon}{\kern0pt}\isanewline}%
\SNIP{definition:OclIsTypeOfBrakeComponent-ABSSensor-1}{%
\ \ \ \ \ \ {\isachardoublequoteopen}{\isacharparenleft}{\kern0pt}X{\isacharcolon}{\kern0pt}{\isacharcolon}{\kern0pt}ABSSensor{\isacharparenright}{\kern0pt}\ {\isachardot}{\kern0pt}oclIsTypeOf{\isacharparenleft}{\kern0pt}BrakeComponent{\isacharparenright}{\kern0pt}\ {\isasymequiv}\ {\isacharparenleft}{\kern0pt}{\isasymlambda}\ {\isasymtau}\ {\isacharcolon}{\kern0pt}{\isacharcolon}{\kern0pt}\ {\isacharparenleft}{\kern0pt}{\isasymAA}\ st{\isacharparenright}{\kern0pt}{\isachardot}{\kern0pt}\isanewline}%
\SNIP{definition:OclIsTypeOfBrakeComponent-ABSSensor-2}{%
\ \ \ \ \ \ \ \ \ \ \ \ case\ X\ {\isasymtau}\ of\isanewline}%
\SNIP{definition:OclIsTypeOfBrakeComponent-ABSSensor-3}{%
\ \ \ \ \ \ \ \ \ \ \ \ \ \ {\isasymbottom}\ {\isasymRightarrow}\ invalid\ {\isasymtau}\ {\isacharbar}{\kern0pt}\isanewline}%
\SNIP{definition:OclIsTypeOfBrakeComponent-ABSSensor-4}{%
\ \ \ \ \ \ \ \ \ \ \ \ \ {\isasymlfloor}{\isasymbottom}{\isasymrfloor}\ {\isasymRightarrow}\ true\ {\isasymtau}\ %
\isamarkupcmt{invalid ??%
}\ {\isacharbar}{\kern0pt}\isanewline}%
\SNIP{definition:OclIsTypeOfBrakeComponent-ABSSensor-5}{%
\ \ \ \ \ \ \ \ \ \ \ \ \ {\isasymlfloor}{\isasymlfloor}{\isacharunderscore}{\kern0pt}{\isasymrfloor}{\isasymrfloor}\ {\isasymRightarrow}\ false\ {\isasymtau}\ {\isacharparenright}{\kern0pt}\ %
\isamarkupcmt{must have actual type ABSSensor otherwise%
}{\isachardoublequoteclose}}%
\SNIP{end:8dea1c-0}{%
\setisabellecontext{Brake{\isacharunderscore}{\kern0pt}System}%
\isakeywordTWO{end}\isamarkupfalse%
}%
\SNIP{overloading:OclIsTypeOfBrakeComponent-0}{%
\setisabellecontext{Brake{\isacharunderscore}{\kern0pt}System}%
\isakeywordONE{overloading}\isamarkupfalse%
\ OclIsTypeOf\isactrlsub B\isactrlsub r\isactrlsub a\isactrlsub k\isactrlsub e\isactrlsub C\isactrlsub o\isactrlsub m\isactrlsub p\isactrlsub o\isactrlsub n\isactrlsub e\isactrlsub n\isactrlsub t\ {\isasymequiv}\ {\isachardoublequoteopen}OclIsTypeOf\isactrlsub B\isactrlsub r\isactrlsub a\isactrlsub k\isactrlsub e\isactrlsub C\isactrlsub o\isactrlsub m\isactrlsub p\isactrlsub o\isactrlsub n\isactrlsub e\isactrlsub n\isactrlsub t\ {\isacharcolon}{\kern0pt}{\isacharcolon}{\kern0pt}\isanewline}%
\SNIP{overloading:OclIsTypeOfBrakeComponent-1}{%
\ \ BrakeCaliper\ {\isasymRightarrow}\ Boolean{\isachardoublequoteclose}\isanewline}%
\SNIP{overloading:OclIsTypeOfBrakeComponent-2}{%
\isakeywordTWO{begin}}%
\SNIP{definition:OclIsTypeOfBrakeComponent-BrakeCaliper-0}{%
\setisabellecontext{Brake{\isacharunderscore}{\kern0pt}System}%
\isakeywordONE{definition}\isamarkupfalse%
\ OclIsTypeOf\isactrlsub B\isactrlsub r\isactrlsub a\isactrlsub k\isactrlsub e\isactrlsub C\isactrlsub o\isactrlsub m\isactrlsub p\isactrlsub o\isactrlsub n\isactrlsub e\isactrlsub n\isactrlsub t{\isacharunderscore}{\kern0pt}BrakeCaliper{\isacharbrackleft}{\kern0pt}code{\isacharunderscore}{\kern0pt}unfold{\isacharbrackright}{\kern0pt}{\isacharcolon}{\kern0pt}\isanewline}%
\SNIP{definition:OclIsTypeOfBrakeComponent-BrakeCaliper-1}{%
\ \ \ \ \ \ {\isachardoublequoteopen}{\isacharparenleft}{\kern0pt}X{\isacharcolon}{\kern0pt}{\isacharcolon}{\kern0pt}BrakeCaliper{\isacharparenright}{\kern0pt}\ {\isachardot}{\kern0pt}oclIsTypeOf{\isacharparenleft}{\kern0pt}BrakeComponent{\isacharparenright}{\kern0pt}\ {\isasymequiv}\ {\isacharparenleft}{\kern0pt}{\isasymlambda}\ {\isasymtau}\ {\isacharcolon}{\kern0pt}{\isacharcolon}{\kern0pt}\ {\isacharparenleft}{\kern0pt}{\isasymAA}\ st{\isacharparenright}{\kern0pt}{\isachardot}{\kern0pt}\isanewline}%
\SNIP{definition:OclIsTypeOfBrakeComponent-BrakeCaliper-2}{%
\ \ \ \ \ \ \ \ \ \ \ \ case\ X\ {\isasymtau}\ of\isanewline}%
\SNIP{definition:OclIsTypeOfBrakeComponent-BrakeCaliper-3}{%
\ \ \ \ \ \ \ \ \ \ \ \ \ \ {\isasymbottom}\ {\isasymRightarrow}\ invalid\ {\isasymtau}\ {\isacharbar}{\kern0pt}\isanewline}%
\SNIP{definition:OclIsTypeOfBrakeComponent-BrakeCaliper-4}{%
\ \ \ \ \ \ \ \ \ \ \ \ \ {\isasymlfloor}{\isasymbottom}{\isasymrfloor}\ {\isasymRightarrow}\ true\ {\isasymtau}\ %
\isamarkupcmt{invalid ??%
}\ {\isacharbar}{\kern0pt}\isanewline}%
\SNIP{definition:OclIsTypeOfBrakeComponent-BrakeCaliper-5}{%
\ \ \ \ \ \ \ \ \ \ \ \ \ {\isasymlfloor}{\isasymlfloor}{\isacharunderscore}{\kern0pt}{\isasymrfloor}{\isasymrfloor}\ {\isasymRightarrow}\ false\ {\isasymtau}\ {\isacharparenright}{\kern0pt}\ %
\isamarkupcmt{must have actual type BrakeCaliper otherwise%
}{\isachardoublequoteclose}}%
\SNIP{end:8dea1c-0}{%
\setisabellecontext{Brake{\isacharunderscore}{\kern0pt}System}%
\isakeywordTWO{end}\isamarkupfalse%
}%
\SNIP{overloading:OclIsTypeOfBrakeComponent-0}{%
\setisabellecontext{Brake{\isacharunderscore}{\kern0pt}System}%
\isakeywordONE{overloading}\isamarkupfalse%
\ OclIsTypeOf\isactrlsub B\isactrlsub r\isactrlsub a\isactrlsub k\isactrlsub e\isactrlsub C\isactrlsub o\isactrlsub m\isactrlsub p\isactrlsub o\isactrlsub n\isactrlsub e\isactrlsub n\isactrlsub t\ {\isasymequiv}\ {\isachardoublequoteopen}OclIsTypeOf\isactrlsub B\isactrlsub r\isactrlsub a\isactrlsub k\isactrlsub e\isactrlsub C\isactrlsub o\isactrlsub m\isactrlsub p\isactrlsub o\isactrlsub n\isactrlsub e\isactrlsub n\isactrlsub t\ {\isacharcolon}{\kern0pt}{\isacharcolon}{\kern0pt}\isanewline}%
\SNIP{overloading:OclIsTypeOfBrakeComponent-1}{%
\ \ BrakeHose\ {\isasymRightarrow}\ Boolean{\isachardoublequoteclose}\isanewline}%
\SNIP{overloading:OclIsTypeOfBrakeComponent-2}{%
\isakeywordTWO{begin}}%
\SNIP{definition:OclIsTypeOfBrakeComponent-BrakeHose-0}{%
\setisabellecontext{Brake{\isacharunderscore}{\kern0pt}System}%
\isakeywordONE{definition}\isamarkupfalse%
\ OclIsTypeOf\isactrlsub B\isactrlsub r\isactrlsub a\isactrlsub k\isactrlsub e\isactrlsub C\isactrlsub o\isactrlsub m\isactrlsub p\isactrlsub o\isactrlsub n\isactrlsub e\isactrlsub n\isactrlsub t{\isacharunderscore}{\kern0pt}BrakeHose{\isacharbrackleft}{\kern0pt}code{\isacharunderscore}{\kern0pt}unfold{\isacharbrackright}{\kern0pt}{\isacharcolon}{\kern0pt}\isanewline}%
\SNIP{definition:OclIsTypeOfBrakeComponent-BrakeHose-1}{%
\ \ \ \ \ \ {\isachardoublequoteopen}{\isacharparenleft}{\kern0pt}X{\isacharcolon}{\kern0pt}{\isacharcolon}{\kern0pt}BrakeHose{\isacharparenright}{\kern0pt}\ {\isachardot}{\kern0pt}oclIsTypeOf{\isacharparenleft}{\kern0pt}BrakeComponent{\isacharparenright}{\kern0pt}\ {\isasymequiv}\ {\isacharparenleft}{\kern0pt}{\isasymlambda}\ {\isasymtau}\ {\isacharcolon}{\kern0pt}{\isacharcolon}{\kern0pt}\ {\isacharparenleft}{\kern0pt}{\isasymAA}\ st{\isacharparenright}{\kern0pt}{\isachardot}{\kern0pt}\isanewline}%
\SNIP{definition:OclIsTypeOfBrakeComponent-BrakeHose-2}{%
\ \ \ \ \ \ \ \ \ \ \ \ case\ X\ {\isasymtau}\ of\isanewline}%
\SNIP{definition:OclIsTypeOfBrakeComponent-BrakeHose-3}{%
\ \ \ \ \ \ \ \ \ \ \ \ \ \ {\isasymbottom}\ {\isasymRightarrow}\ invalid\ {\isasymtau}\ {\isacharbar}{\kern0pt}\isanewline}%
\SNIP{definition:OclIsTypeOfBrakeComponent-BrakeHose-4}{%
\ \ \ \ \ \ \ \ \ \ \ \ \ {\isasymlfloor}{\isasymbottom}{\isasymrfloor}\ {\isasymRightarrow}\ true\ {\isasymtau}\ %
\isamarkupcmt{invalid ??%
}\ {\isacharbar}{\kern0pt}\isanewline}%
\SNIP{definition:OclIsTypeOfBrakeComponent-BrakeHose-5}{%
\ \ \ \ \ \ \ \ \ \ \ \ \ {\isasymlfloor}{\isasymlfloor}{\isacharunderscore}{\kern0pt}{\isasymrfloor}{\isasymrfloor}\ {\isasymRightarrow}\ false\ {\isasymtau}\ {\isacharparenright}{\kern0pt}\ %
\isamarkupcmt{must have actual type BrakeHose otherwise%
}{\isachardoublequoteclose}}%
\SNIP{end:8dea1c-0}{%
\setisabellecontext{Brake{\isacharunderscore}{\kern0pt}System}%
\isakeywordTWO{end}\isamarkupfalse%
}%
\SNIP{overloading:OclIsTypeOfBrakeComponent-0}{%
\setisabellecontext{Brake{\isacharunderscore}{\kern0pt}System}%
\isakeywordONE{overloading}\isamarkupfalse%
\ OclIsTypeOf\isactrlsub B\isactrlsub r\isactrlsub a\isactrlsub k\isactrlsub e\isactrlsub C\isactrlsub o\isactrlsub m\isactrlsub p\isactrlsub o\isactrlsub n\isactrlsub e\isactrlsub n\isactrlsub t\ {\isasymequiv}\ {\isachardoublequoteopen}OclIsTypeOf\isactrlsub B\isactrlsub r\isactrlsub a\isactrlsub k\isactrlsub e\isactrlsub C\isactrlsub o\isactrlsub m\isactrlsub p\isactrlsub o\isactrlsub n\isactrlsub e\isactrlsub n\isactrlsub t\ {\isacharcolon}{\kern0pt}{\isacharcolon}{\kern0pt}\isanewline}%
\SNIP{overloading:OclIsTypeOfBrakeComponent-1}{%
\ \ BrakeDisk\ {\isasymRightarrow}\ Boolean{\isachardoublequoteclose}\isanewline}%
\SNIP{overloading:OclIsTypeOfBrakeComponent-2}{%
\isakeywordTWO{begin}}%
\SNIP{definition:OclIsTypeOfBrakeComponent-BrakeDisk-0}{%
\setisabellecontext{Brake{\isacharunderscore}{\kern0pt}System}%
\isakeywordONE{definition}\isamarkupfalse%
\ OclIsTypeOf\isactrlsub B\isactrlsub r\isactrlsub a\isactrlsub k\isactrlsub e\isactrlsub C\isactrlsub o\isactrlsub m\isactrlsub p\isactrlsub o\isactrlsub n\isactrlsub e\isactrlsub n\isactrlsub t{\isacharunderscore}{\kern0pt}BrakeDisk{\isacharbrackleft}{\kern0pt}code{\isacharunderscore}{\kern0pt}unfold{\isacharbrackright}{\kern0pt}{\isacharcolon}{\kern0pt}\isanewline}%
\SNIP{definition:OclIsTypeOfBrakeComponent-BrakeDisk-1}{%
\ \ \ \ \ \ {\isachardoublequoteopen}{\isacharparenleft}{\kern0pt}X{\isacharcolon}{\kern0pt}{\isacharcolon}{\kern0pt}BrakeDisk{\isacharparenright}{\kern0pt}\ {\isachardot}{\kern0pt}oclIsTypeOf{\isacharparenleft}{\kern0pt}BrakeComponent{\isacharparenright}{\kern0pt}\ {\isasymequiv}\ {\isacharparenleft}{\kern0pt}{\isasymlambda}\ {\isasymtau}\ {\isacharcolon}{\kern0pt}{\isacharcolon}{\kern0pt}\ {\isacharparenleft}{\kern0pt}{\isasymAA}\ st{\isacharparenright}{\kern0pt}{\isachardot}{\kern0pt}\isanewline}%
\SNIP{definition:OclIsTypeOfBrakeComponent-BrakeDisk-2}{%
\ \ \ \ \ \ \ \ \ \ \ \ case\ X\ {\isasymtau}\ of\isanewline}%
\SNIP{definition:OclIsTypeOfBrakeComponent-BrakeDisk-3}{%
\ \ \ \ \ \ \ \ \ \ \ \ \ \ {\isasymbottom}\ {\isasymRightarrow}\ invalid\ {\isasymtau}\ {\isacharbar}{\kern0pt}\isanewline}%
\SNIP{definition:OclIsTypeOfBrakeComponent-BrakeDisk-4}{%
\ \ \ \ \ \ \ \ \ \ \ \ \ {\isasymlfloor}{\isasymbottom}{\isasymrfloor}\ {\isasymRightarrow}\ true\ {\isasymtau}\ %
\isamarkupcmt{invalid ??%
}\ {\isacharbar}{\kern0pt}\isanewline}%
\SNIP{definition:OclIsTypeOfBrakeComponent-BrakeDisk-5}{%
\ \ \ \ \ \ \ \ \ \ \ \ \ {\isasymlfloor}{\isasymlfloor}{\isacharunderscore}{\kern0pt}{\isasymrfloor}{\isasymrfloor}\ {\isasymRightarrow}\ false\ {\isasymtau}\ {\isacharparenright}{\kern0pt}\ %
\isamarkupcmt{must have actual type BrakeDisk otherwise%
}{\isachardoublequoteclose}}%
\SNIP{end:8dea1c-0}{%
\setisabellecontext{Brake{\isacharunderscore}{\kern0pt}System}%
\isakeywordTWO{end}\isamarkupfalse%
}%
\SNIP{overloading:OclIsTypeOfBrakeComponent-0}{%
\setisabellecontext{Brake{\isacharunderscore}{\kern0pt}System}%
\isakeywordONE{overloading}\isamarkupfalse%
\ OclIsTypeOf\isactrlsub B\isactrlsub r\isactrlsub a\isactrlsub k\isactrlsub e\isactrlsub C\isactrlsub o\isactrlsub m\isactrlsub p\isactrlsub o\isactrlsub n\isactrlsub e\isactrlsub n\isactrlsub t\ {\isasymequiv}\ {\isachardoublequoteopen}OclIsTypeOf\isactrlsub B\isactrlsub r\isactrlsub a\isactrlsub k\isactrlsub e\isactrlsub C\isactrlsub o\isactrlsub m\isactrlsub p\isactrlsub o\isactrlsub n\isactrlsub e\isactrlsub n\isactrlsub t\ {\isacharcolon}{\kern0pt}{\isacharcolon}{\kern0pt}\isanewline}%
\SNIP{overloading:OclIsTypeOfBrakeComponent-1}{%
\ \ BrakePad\ {\isasymRightarrow}\ Boolean{\isachardoublequoteclose}\isanewline}%
\SNIP{overloading:OclIsTypeOfBrakeComponent-2}{%
\isakeywordTWO{begin}}%
\SNIP{definition:OclIsTypeOfBrakeComponent-BrakePad-0}{%
\setisabellecontext{Brake{\isacharunderscore}{\kern0pt}System}%
\isakeywordONE{definition}\isamarkupfalse%
\ OclIsTypeOf\isactrlsub B\isactrlsub r\isactrlsub a\isactrlsub k\isactrlsub e\isactrlsub C\isactrlsub o\isactrlsub m\isactrlsub p\isactrlsub o\isactrlsub n\isactrlsub e\isactrlsub n\isactrlsub t{\isacharunderscore}{\kern0pt}BrakePad{\isacharbrackleft}{\kern0pt}code{\isacharunderscore}{\kern0pt}unfold{\isacharbrackright}{\kern0pt}{\isacharcolon}{\kern0pt}\isanewline}%
\SNIP{definition:OclIsTypeOfBrakeComponent-BrakePad-1}{%
\ \ \ \ \ \ {\isachardoublequoteopen}{\isacharparenleft}{\kern0pt}X{\isacharcolon}{\kern0pt}{\isacharcolon}{\kern0pt}BrakePad{\isacharparenright}{\kern0pt}\ {\isachardot}{\kern0pt}oclIsTypeOf{\isacharparenleft}{\kern0pt}BrakeComponent{\isacharparenright}{\kern0pt}\ {\isasymequiv}\ {\isacharparenleft}{\kern0pt}{\isasymlambda}\ {\isasymtau}\ {\isacharcolon}{\kern0pt}{\isacharcolon}{\kern0pt}\ {\isacharparenleft}{\kern0pt}{\isasymAA}\ st{\isacharparenright}{\kern0pt}{\isachardot}{\kern0pt}\isanewline}%
\SNIP{definition:OclIsTypeOfBrakeComponent-BrakePad-2}{%
\ \ \ \ \ \ \ \ \ \ \ \ case\ X\ {\isasymtau}\ of\isanewline}%
\SNIP{definition:OclIsTypeOfBrakeComponent-BrakePad-3}{%
\ \ \ \ \ \ \ \ \ \ \ \ \ \ {\isasymbottom}\ {\isasymRightarrow}\ invalid\ {\isasymtau}\ {\isacharbar}{\kern0pt}\isanewline}%
\SNIP{definition:OclIsTypeOfBrakeComponent-BrakePad-4}{%
\ \ \ \ \ \ \ \ \ \ \ \ \ {\isasymlfloor}{\isasymbottom}{\isasymrfloor}\ {\isasymRightarrow}\ true\ {\isasymtau}\ %
\isamarkupcmt{invalid ??%
}\ {\isacharbar}{\kern0pt}\isanewline}%
\SNIP{definition:OclIsTypeOfBrakeComponent-BrakePad-5}{%
\ \ \ \ \ \ \ \ \ \ \ \ \ {\isasymlfloor}{\isasymlfloor}{\isacharunderscore}{\kern0pt}{\isasymrfloor}{\isasymrfloor}\ {\isasymRightarrow}\ false\ {\isasymtau}\ {\isacharparenright}{\kern0pt}\ %
\isamarkupcmt{must have actual type BrakePad otherwise%
}{\isachardoublequoteclose}}%
\SNIP{end:8dea1c-0}{%
\setisabellecontext{Brake{\isacharunderscore}{\kern0pt}System}%
\isakeywordTWO{end}\isamarkupfalse%
}%
\SNIP{overloading:OclIsTypeOfParameter-0}{%
\setisabellecontext{Brake{\isacharunderscore}{\kern0pt}System}%
\isakeywordONE{overloading}\isamarkupfalse%
\ OclIsTypeOf\isactrlsub P\isactrlsub a\isactrlsub r\isactrlsub a\isactrlsub m\isactrlsub e\isactrlsub t\isactrlsub e\isactrlsub r\ {\isasymequiv}\ {\isachardoublequoteopen}OclIsTypeOf\isactrlsub P\isactrlsub a\isactrlsub r\isactrlsub a\isactrlsub m\isactrlsub e\isactrlsub t\isactrlsub e\isactrlsub r\ {\isacharcolon}{\kern0pt}{\isacharcolon}{\kern0pt}\isanewline}%
\SNIP{overloading:OclIsTypeOfParameter-1}{%
\ \ NumericParameter\ {\isasymRightarrow}\ Boolean{\isachardoublequoteclose}\isanewline}%
\SNIP{overloading:OclIsTypeOfParameter-2}{%
\isakeywordTWO{begin}}%
\SNIP{definition:OclIsTypeOfParameter-NumericParameter-0}{%
\setisabellecontext{Brake{\isacharunderscore}{\kern0pt}System}%
\isakeywordONE{definition}\isamarkupfalse%
\ OclIsTypeOf\isactrlsub P\isactrlsub a\isactrlsub r\isactrlsub a\isactrlsub m\isactrlsub e\isactrlsub t\isactrlsub e\isactrlsub r{\isacharunderscore}{\kern0pt}NumericParameter{\isacharbrackleft}{\kern0pt}code{\isacharunderscore}{\kern0pt}unfold{\isacharbrackright}{\kern0pt}{\isacharcolon}{\kern0pt}\isanewline}%
\SNIP{definition:OclIsTypeOfParameter-NumericParameter-1}{%
\ \ \ \ \ \ {\isachardoublequoteopen}{\isacharparenleft}{\kern0pt}X{\isacharcolon}{\kern0pt}{\isacharcolon}{\kern0pt}NumericParameter{\isacharparenright}{\kern0pt}\ {\isachardot}{\kern0pt}oclIsTypeOf{\isacharparenleft}{\kern0pt}Parameter{\isacharparenright}{\kern0pt}\ {\isasymequiv}\ {\isacharparenleft}{\kern0pt}{\isasymlambda}\ {\isasymtau}\ {\isacharcolon}{\kern0pt}{\isacharcolon}{\kern0pt}\ {\isacharparenleft}{\kern0pt}{\isasymAA}\ st{\isacharparenright}{\kern0pt}{\isachardot}{\kern0pt}\isanewline}%
\SNIP{definition:OclIsTypeOfParameter-NumericParameter-2}{%
\ \ \ \ \ \ \ \ \ \ \ \ case\ X\ {\isasymtau}\ of\isanewline}%
\SNIP{definition:OclIsTypeOfParameter-NumericParameter-3}{%
\ \ \ \ \ \ \ \ \ \ \ \ \ \ {\isasymbottom}\ {\isasymRightarrow}\ invalid\ {\isasymtau}\ {\isacharbar}{\kern0pt}\isanewline}%
\SNIP{definition:OclIsTypeOfParameter-NumericParameter-4}{%
\ \ \ \ \ \ \ \ \ \ \ \ \ {\isasymlfloor}{\isasymbottom}{\isasymrfloor}\ {\isasymRightarrow}\ true\ {\isasymtau}\ %
\isamarkupcmt{invalid ??%
}\ {\isacharbar}{\kern0pt}\isanewline}%
\SNIP{definition:OclIsTypeOfParameter-NumericParameter-5}{%
\ \ \ \ \ \ \ \ \ \ \ \ \ {\isasymlfloor}{\isasymlfloor}{\isacharunderscore}{\kern0pt}{\isasymrfloor}{\isasymrfloor}\ {\isasymRightarrow}\ false\ {\isasymtau}\ {\isacharparenright}{\kern0pt}\ %
\isamarkupcmt{must have actual type NumericParameter otherwise%
}{\isachardoublequoteclose}}%
\SNIP{end:8dea1c-0}{%
\setisabellecontext{Brake{\isacharunderscore}{\kern0pt}System}%
\isakeywordTWO{end}\isamarkupfalse%
}%
\SNIP{overloading:OclIsTypeOfParameter-0}{%
\setisabellecontext{Brake{\isacharunderscore}{\kern0pt}System}%
\isakeywordONE{overloading}\isamarkupfalse%
\ OclIsTypeOf\isactrlsub P\isactrlsub a\isactrlsub r\isactrlsub a\isactrlsub m\isactrlsub e\isactrlsub t\isactrlsub e\isactrlsub r\ {\isasymequiv}\ {\isachardoublequoteopen}OclIsTypeOf\isactrlsub P\isactrlsub a\isactrlsub r\isactrlsub a\isactrlsub m\isactrlsub e\isactrlsub t\isactrlsub e\isactrlsub r\ {\isacharcolon}{\kern0pt}{\isacharcolon}{\kern0pt}\isanewline}%
\SNIP{overloading:OclIsTypeOfParameter-1}{%
\ \ StringParameter\ {\isasymRightarrow}\ Boolean{\isachardoublequoteclose}\isanewline}%
\SNIP{overloading:OclIsTypeOfParameter-2}{%
\isakeywordTWO{begin}}%
\SNIP{definition:OclIsTypeOfParameter-StringParameter-0}{%
\setisabellecontext{Brake{\isacharunderscore}{\kern0pt}System}%
\isakeywordONE{definition}\isamarkupfalse%
\ OclIsTypeOf\isactrlsub P\isactrlsub a\isactrlsub r\isactrlsub a\isactrlsub m\isactrlsub e\isactrlsub t\isactrlsub e\isactrlsub r{\isacharunderscore}{\kern0pt}StringParameter{\isacharbrackleft}{\kern0pt}code{\isacharunderscore}{\kern0pt}unfold{\isacharbrackright}{\kern0pt}{\isacharcolon}{\kern0pt}\isanewline}%
\SNIP{definition:OclIsTypeOfParameter-StringParameter-1}{%
\ \ \ \ \ \ {\isachardoublequoteopen}{\isacharparenleft}{\kern0pt}X{\isacharcolon}{\kern0pt}{\isacharcolon}{\kern0pt}StringParameter{\isacharparenright}{\kern0pt}\ {\isachardot}{\kern0pt}oclIsTypeOf{\isacharparenleft}{\kern0pt}Parameter{\isacharparenright}{\kern0pt}\ {\isasymequiv}\ {\isacharparenleft}{\kern0pt}{\isasymlambda}\ {\isasymtau}\ {\isacharcolon}{\kern0pt}{\isacharcolon}{\kern0pt}\ {\isacharparenleft}{\kern0pt}{\isasymAA}\ st{\isacharparenright}{\kern0pt}{\isachardot}{\kern0pt}\isanewline}%
\SNIP{definition:OclIsTypeOfParameter-StringParameter-2}{%
\ \ \ \ \ \ \ \ \ \ \ \ case\ X\ {\isasymtau}\ of\isanewline}%
\SNIP{definition:OclIsTypeOfParameter-StringParameter-3}{%
\ \ \ \ \ \ \ \ \ \ \ \ \ \ {\isasymbottom}\ {\isasymRightarrow}\ invalid\ {\isasymtau}\ {\isacharbar}{\kern0pt}\isanewline}%
\SNIP{definition:OclIsTypeOfParameter-StringParameter-4}{%
\ \ \ \ \ \ \ \ \ \ \ \ \ {\isasymlfloor}{\isasymbottom}{\isasymrfloor}\ {\isasymRightarrow}\ true\ {\isasymtau}\ %
\isamarkupcmt{invalid ??%
}\ {\isacharbar}{\kern0pt}\isanewline}%
\SNIP{definition:OclIsTypeOfParameter-StringParameter-5}{%
\ \ \ \ \ \ \ \ \ \ \ \ \ {\isasymlfloor}{\isasymlfloor}{\isacharunderscore}{\kern0pt}{\isasymrfloor}{\isasymrfloor}\ {\isasymRightarrow}\ false\ {\isasymtau}\ {\isacharparenright}{\kern0pt}\ %
\isamarkupcmt{must have actual type StringParameter otherwise%
}{\isachardoublequoteclose}}%
\SNIP{end:8dea1c-0}{%
\setisabellecontext{Brake{\isacharunderscore}{\kern0pt}System}%
\isakeywordTWO{end}\isamarkupfalse%
}%
\SNIP{overloading:OclIsTypeOfParameter-0}{%
\setisabellecontext{Brake{\isacharunderscore}{\kern0pt}System}%
\isakeywordONE{overloading}\isamarkupfalse%
\ OclIsTypeOf\isactrlsub P\isactrlsub a\isactrlsub r\isactrlsub a\isactrlsub m\isactrlsub e\isactrlsub t\isactrlsub e\isactrlsub r\ {\isasymequiv}\ {\isachardoublequoteopen}OclIsTypeOf\isactrlsub P\isactrlsub a\isactrlsub r\isactrlsub a\isactrlsub m\isactrlsub e\isactrlsub t\isactrlsub e\isactrlsub r\ {\isacharcolon}{\kern0pt}{\isacharcolon}{\kern0pt}\isanewline}%
\SNIP{overloading:OclIsTypeOfParameter-1}{%
\ \ BooleanParameter\ {\isasymRightarrow}\ Boolean{\isachardoublequoteclose}\isanewline}%
\SNIP{overloading:OclIsTypeOfParameter-2}{%
\isakeywordTWO{begin}}%
\SNIP{definition:OclIsTypeOfParameter-BooleanParameter-0}{%
\setisabellecontext{Brake{\isacharunderscore}{\kern0pt}System}%
\isakeywordONE{definition}\isamarkupfalse%
\ OclIsTypeOf\isactrlsub P\isactrlsub a\isactrlsub r\isactrlsub a\isactrlsub m\isactrlsub e\isactrlsub t\isactrlsub e\isactrlsub r{\isacharunderscore}{\kern0pt}BooleanParameter{\isacharbrackleft}{\kern0pt}code{\isacharunderscore}{\kern0pt}unfold{\isacharbrackright}{\kern0pt}{\isacharcolon}{\kern0pt}\isanewline}%
\SNIP{definition:OclIsTypeOfParameter-BooleanParameter-1}{%
\ \ \ \ \ \ {\isachardoublequoteopen}{\isacharparenleft}{\kern0pt}X{\isacharcolon}{\kern0pt}{\isacharcolon}{\kern0pt}BooleanParameter{\isacharparenright}{\kern0pt}\ {\isachardot}{\kern0pt}oclIsTypeOf{\isacharparenleft}{\kern0pt}Parameter{\isacharparenright}{\kern0pt}\ {\isasymequiv}\ {\isacharparenleft}{\kern0pt}{\isasymlambda}\ {\isasymtau}\ {\isacharcolon}{\kern0pt}{\isacharcolon}{\kern0pt}\ {\isacharparenleft}{\kern0pt}{\isasymAA}\ st{\isacharparenright}{\kern0pt}{\isachardot}{\kern0pt}\isanewline}%
\SNIP{definition:OclIsTypeOfParameter-BooleanParameter-2}{%
\ \ \ \ \ \ \ \ \ \ \ \ case\ X\ {\isasymtau}\ of\isanewline}%
\SNIP{definition:OclIsTypeOfParameter-BooleanParameter-3}{%
\ \ \ \ \ \ \ \ \ \ \ \ \ \ {\isasymbottom}\ {\isasymRightarrow}\ invalid\ {\isasymtau}\ {\isacharbar}{\kern0pt}\isanewline}%
\SNIP{definition:OclIsTypeOfParameter-BooleanParameter-4}{%
\ \ \ \ \ \ \ \ \ \ \ \ \ {\isasymlfloor}{\isasymbottom}{\isasymrfloor}\ {\isasymRightarrow}\ true\ {\isasymtau}\ %
\isamarkupcmt{invalid ??%
}\ {\isacharbar}{\kern0pt}\isanewline}%
\SNIP{definition:OclIsTypeOfParameter-BooleanParameter-5}{%
\ \ \ \ \ \ \ \ \ \ \ \ \ {\isasymlfloor}{\isasymlfloor}{\isacharunderscore}{\kern0pt}{\isasymrfloor}{\isasymrfloor}\ {\isasymRightarrow}\ false\ {\isasymtau}\ {\isacharparenright}{\kern0pt}\ %
\isamarkupcmt{must have actual type BooleanParameter otherwise%
}{\isachardoublequoteclose}}%
\SNIP{end:8dea1c-0}{%
\setisabellecontext{Brake{\isacharunderscore}{\kern0pt}System}%
\isakeywordTWO{end}\isamarkupfalse%
}%
\SNIP{subsubsection:05c088-0}{%
\setisabellecontext{Brake{\isacharunderscore}{\kern0pt}System}%
\isadelimdocument
\endisadelimdocument
\isatagdocument
Context Passing\isamarkuptrue%
\endisatagdocument
\isadelimdocument
\endisadelimdocument
}%
\SNIP{lemma:cp-OclIsTypeOfBrakeComponent-ABSSensor-ABSSensor-0}{%
\setisabellecontext{Brake{\isacharunderscore}{\kern0pt}System}%
\isakeywordONE{lemma}\isamarkupfalse%
\ cp{\isacharunderscore}{\kern0pt}OclIsTypeOf\isactrlsub B\isactrlsub r\isactrlsub a\isactrlsub k\isactrlsub e\isactrlsub C\isactrlsub o\isactrlsub m\isactrlsub p\isactrlsub o\isactrlsub n\isactrlsub e\isactrlsub n\isactrlsub t{\isacharunderscore}{\kern0pt}ABSSensor{\isacharunderscore}{\kern0pt}ABSSensor{\isacharcolon}{\kern0pt}\isanewline}%
\SNIP{lemma:cp-OclIsTypeOfBrakeComponent-ABSSensor-ABSSensor-1}{%
\ \ {\isachardoublequoteopen}cp\ P\ {\isasymLongrightarrow}\ cp{\isacharparenleft}{\kern0pt}{\isasymlambda}X\ {\isachardot}{\kern0pt}{\isacharparenleft}{\kern0pt}P{\isacharparenleft}{\kern0pt}X{\isacharcolon}{\kern0pt}{\isacharcolon}{\kern0pt}ABSSensor{\isacharparenright}{\kern0pt}{\isacharcolon}{\kern0pt}{\isacharcolon}{\kern0pt}ABSSensor{\isacharparenright}{\kern0pt}{\isachardot}{\kern0pt}oclIsTypeOf{\isacharparenleft}{\kern0pt}BrakeComponent{\isacharparenright}{\kern0pt}{\isacharparenright}{\kern0pt}{\isachardoublequoteclose}\isadelimproof
\endisadelimproof
\isanewline}%
\SNIP{lemma:cp-OclIsTypeOfBrakeComponent-ABSSensor-ABSSensor-2}{%
\isadelimproof
\ \ \endisadelimproof
\isatagproof
\isakeywordONE{by}\isamarkupfalse%
{\isacharparenleft}{\kern0pt}rule\ cpI{\isadigit{1}}{\isacharcomma}{\kern0pt}\ simp{\isacharunderscore}{\kern0pt}all\ add{\isacharcolon}{\kern0pt}\ OclIsTypeOf\isactrlsub B\isactrlsub r\isactrlsub a\isactrlsub k\isactrlsub e\isactrlsub C\isactrlsub o\isactrlsub m\isactrlsub p\isactrlsub o\isactrlsub n\isactrlsub e\isactrlsub n\isactrlsub t{\isacharunderscore}{\kern0pt}ABSSensor{\isacharparenright}{\kern0pt}\endisatagproof
\isadelimproof
\endisadelimproof
}%
\SNIP{lemma:cp-OclIsTypeOfBrakeComponent-ABSSensor-BrakeComponent-0}{%
\setisabellecontext{Brake{\isacharunderscore}{\kern0pt}System}%
\isakeywordONE{lemma}\isamarkupfalse%
\ cp{\isacharunderscore}{\kern0pt}OclIsTypeOf\isactrlsub B\isactrlsub r\isactrlsub a\isactrlsub k\isactrlsub e\isactrlsub C\isactrlsub o\isactrlsub m\isactrlsub p\isactrlsub o\isactrlsub n\isactrlsub e\isactrlsub n\isactrlsub t{\isacharunderscore}{\kern0pt}ABSSensor{\isacharunderscore}{\kern0pt}BrakeComponent{\isacharcolon}{\kern0pt}\isanewline}%
\SNIP{lemma:cp-OclIsTypeOfBrakeComponent-ABSSensor-BrakeComponent-1}{%
\ \ {\isachardoublequoteopen}cp\ P\ {\isasymLongrightarrow}\ cp{\isacharparenleft}{\kern0pt}{\isasymlambda}X\ {\isachardot}{\kern0pt}{\isacharparenleft}{\kern0pt}P{\isacharparenleft}{\kern0pt}X{\isacharcolon}{\kern0pt}{\isacharcolon}{\kern0pt}ABSSensor{\isacharparenright}{\kern0pt}{\isacharcolon}{\kern0pt}{\isacharcolon}{\kern0pt}BrakeComponent{\isacharparenright}{\kern0pt}{\isachardot}{\kern0pt}oclIsTypeOf{\isacharparenleft}{\kern0pt}BrakeComponent{\isacharparenright}{\kern0pt}{\isacharparenright}{\kern0pt}{\isachardoublequoteclose}\isadelimproof
\endisadelimproof
\isanewline}%
\SNIP{lemma:cp-OclIsTypeOfBrakeComponent-ABSSensor-BrakeComponent-2}{%
\isadelimproof
\ \ \endisadelimproof
\isatagproof
\isakeywordONE{by}\isamarkupfalse%
{\isacharparenleft}{\kern0pt}rule\ cpI{\isadigit{1}}{\isacharcomma}{\kern0pt}\ simp{\isacharunderscore}{\kern0pt}all\ add{\isacharcolon}{\kern0pt}\ OclIsTypeOf\isactrlsub B\isactrlsub r\isactrlsub a\isactrlsub k\isactrlsub e\isactrlsub C\isactrlsub o\isactrlsub m\isactrlsub p\isactrlsub o\isactrlsub n\isactrlsub e\isactrlsub n\isactrlsub t{\isacharunderscore}{\kern0pt}BrakeComponent{\isacharparenright}{\kern0pt}\endisatagproof
\isadelimproof
\endisadelimproof
}%
\SNIP{lemma:cp-OclIsTypeOfBrakeComponent-BrakeComponent-ABSSensor-0}{%
\setisabellecontext{Brake{\isacharunderscore}{\kern0pt}System}%
\isakeywordONE{lemma}\isamarkupfalse%
\ cp{\isacharunderscore}{\kern0pt}OclIsTypeOf\isactrlsub B\isactrlsub r\isactrlsub a\isactrlsub k\isactrlsub e\isactrlsub C\isactrlsub o\isactrlsub m\isactrlsub p\isactrlsub o\isactrlsub n\isactrlsub e\isactrlsub n\isactrlsub t{\isacharunderscore}{\kern0pt}BrakeComponent{\isacharunderscore}{\kern0pt}ABSSensor{\isacharcolon}{\kern0pt}\isanewline}%
\SNIP{lemma:cp-OclIsTypeOfBrakeComponent-BrakeComponent-ABSSensor-1}{%
\ \ {\isachardoublequoteopen}cp\ P\ {\isasymLongrightarrow}\ cp{\isacharparenleft}{\kern0pt}{\isasymlambda}X\ {\isachardot}{\kern0pt}{\isacharparenleft}{\kern0pt}P{\isacharparenleft}{\kern0pt}X{\isacharcolon}{\kern0pt}{\isacharcolon}{\kern0pt}BrakeComponent{\isacharparenright}{\kern0pt}{\isacharcolon}{\kern0pt}{\isacharcolon}{\kern0pt}ABSSensor{\isacharparenright}{\kern0pt}{\isachardot}{\kern0pt}oclIsTypeOf{\isacharparenleft}{\kern0pt}BrakeComponent{\isacharparenright}{\kern0pt}{\isacharparenright}{\kern0pt}{\isachardoublequoteclose}\isadelimproof
\endisadelimproof
\isanewline}%
\SNIP{lemma:cp-OclIsTypeOfBrakeComponent-BrakeComponent-ABSSensor-2}{%
\isadelimproof
\ \ \endisadelimproof
\isatagproof
\isakeywordONE{by}\isamarkupfalse%
{\isacharparenleft}{\kern0pt}rule\ cpI{\isadigit{1}}{\isacharcomma}{\kern0pt}\ simp{\isacharunderscore}{\kern0pt}all\ add{\isacharcolon}{\kern0pt}\ OclIsTypeOf\isactrlsub B\isactrlsub r\isactrlsub a\isactrlsub k\isactrlsub e\isactrlsub C\isactrlsub o\isactrlsub m\isactrlsub p\isactrlsub o\isactrlsub n\isactrlsub e\isactrlsub n\isactrlsub t{\isacharunderscore}{\kern0pt}ABSSensor{\isacharparenright}{\kern0pt}\endisatagproof
\isadelimproof
\endisadelimproof
}%
\SNIP{lemma:cp-OclIsTypeOfABSSensor-BrakeComponent-ABSSensor-0}{%
\setisabellecontext{Brake{\isacharunderscore}{\kern0pt}System}%
\isakeywordONE{lemma}\isamarkupfalse%
\ cp{\isacharunderscore}{\kern0pt}OclIsTypeOf\isactrlsub A\isactrlsub B\isactrlsub S\isactrlsub S\isactrlsub e\isactrlsub n\isactrlsub s\isactrlsub o\isactrlsub r{\isacharunderscore}{\kern0pt}BrakeComponent{\isacharunderscore}{\kern0pt}ABSSensor{\isacharcolon}{\kern0pt}\isanewline}%
\SNIP{lemma:cp-OclIsTypeOfABSSensor-BrakeComponent-ABSSensor-1}{%
\ \ {\isachardoublequoteopen}cp\ P\ {\isasymLongrightarrow}\ cp{\isacharparenleft}{\kern0pt}{\isasymlambda}X\ {\isachardot}{\kern0pt}{\isacharparenleft}{\kern0pt}P{\isacharparenleft}{\kern0pt}X{\isacharcolon}{\kern0pt}{\isacharcolon}{\kern0pt}BrakeComponent{\isacharparenright}{\kern0pt}{\isacharcolon}{\kern0pt}{\isacharcolon}{\kern0pt}ABSSensor{\isacharparenright}{\kern0pt}{\isachardot}{\kern0pt}oclIsTypeOf{\isacharparenleft}{\kern0pt}ABSSensor{\isacharparenright}{\kern0pt}{\isacharparenright}{\kern0pt}{\isachardoublequoteclose}\isadelimproof
\endisadelimproof
\isanewline}%
\SNIP{lemma:cp-OclIsTypeOfABSSensor-BrakeComponent-ABSSensor-2}{%
\isadelimproof
\ \ \endisadelimproof
\isatagproof
\isakeywordONE{by}\isamarkupfalse%
{\isacharparenleft}{\kern0pt}rule\ cpI{\isadigit{1}}{\isacharcomma}{\kern0pt}\ simp{\isacharunderscore}{\kern0pt}all\ add{\isacharcolon}{\kern0pt}\ OclIsTypeOf\isactrlsub A\isactrlsub B\isactrlsub S\isactrlsub S\isactrlsub e\isactrlsub n\isactrlsub s\isactrlsub o\isactrlsub r{\isacharunderscore}{\kern0pt}ABSSensor{\isacharparenright}{\kern0pt}\endisatagproof
\isadelimproof
\endisadelimproof
}%
\SNIP{lemma:cp-OclIsTypeOfBrakeComponent-BrakeCaliper-BrakeCaliper-0}{%
\setisabellecontext{Brake{\isacharunderscore}{\kern0pt}System}%
\isakeywordONE{lemma}\isamarkupfalse%
\ cp{\isacharunderscore}{\kern0pt}OclIsTypeOf\isactrlsub B\isactrlsub r\isactrlsub a\isactrlsub k\isactrlsub e\isactrlsub C\isactrlsub o\isactrlsub m\isactrlsub p\isactrlsub o\isactrlsub n\isactrlsub e\isactrlsub n\isactrlsub t{\isacharunderscore}{\kern0pt}BrakeCaliper{\isacharunderscore}{\kern0pt}BrakeCaliper{\isacharcolon}{\kern0pt}\isanewline}%
\SNIP{lemma:cp-OclIsTypeOfBrakeComponent-BrakeCaliper-BrakeCaliper-1}{%
\ \ {\isachardoublequoteopen}cp\ P\ {\isasymLongrightarrow}\ cp{\isacharparenleft}{\kern0pt}{\isasymlambda}X\ {\isachardot}{\kern0pt}{\isacharparenleft}{\kern0pt}P{\isacharparenleft}{\kern0pt}X{\isacharcolon}{\kern0pt}{\isacharcolon}{\kern0pt}BrakeCaliper{\isacharparenright}{\kern0pt}{\isacharcolon}{\kern0pt}{\isacharcolon}{\kern0pt}BrakeCaliper{\isacharparenright}{\kern0pt}{\isachardot}{\kern0pt}oclIsTypeOf{\isacharparenleft}{\kern0pt}BrakeComponent{\isacharparenright}{\kern0pt}{\isacharparenright}{\kern0pt}{\isachardoublequoteclose}\isadelimproof
\endisadelimproof
\isanewline}%
\SNIP{lemma:cp-OclIsTypeOfBrakeComponent-BrakeCaliper-BrakeCaliper-2}{%
\isadelimproof
\ \ \endisadelimproof
\isatagproof
\isakeywordONE{by}\isamarkupfalse%
{\isacharparenleft}{\kern0pt}rule\ cpI{\isadigit{1}}{\isacharcomma}{\kern0pt}\ simp{\isacharunderscore}{\kern0pt}all\ add{\isacharcolon}{\kern0pt}\ OclIsTypeOf\isactrlsub B\isactrlsub r\isactrlsub a\isactrlsub k\isactrlsub e\isactrlsub C\isactrlsub o\isactrlsub m\isactrlsub p\isactrlsub o\isactrlsub n\isactrlsub e\isactrlsub n\isactrlsub t{\isacharunderscore}{\kern0pt}BrakeCaliper{\isacharparenright}{\kern0pt}\endisatagproof
\isadelimproof
\endisadelimproof
}%
\SNIP{lemma:cp-OclIsTypeOfBrakeComponent-BrakeCaliper-BrakeComponent-0}{%
\setisabellecontext{Brake{\isacharunderscore}{\kern0pt}System}%
\isakeywordONE{lemma}\isamarkupfalse%
\ cp{\isacharunderscore}{\kern0pt}OclIsTypeOf\isactrlsub B\isactrlsub r\isactrlsub a\isactrlsub k\isactrlsub e\isactrlsub C\isactrlsub o\isactrlsub m\isactrlsub p\isactrlsub o\isactrlsub n\isactrlsub e\isactrlsub n\isactrlsub t{\isacharunderscore}{\kern0pt}BrakeCaliper{\isacharunderscore}{\kern0pt}BrakeComponent{\isacharcolon}{\kern0pt}\isanewline}%
\SNIP{lemma:cp-OclIsTypeOfBrakeComponent-BrakeCaliper-BrakeComponent-1}{%
\ \ {\isachardoublequoteopen}cp\ P\ {\isasymLongrightarrow}\ cp{\isacharparenleft}{\kern0pt}{\isasymlambda}X\ {\isachardot}{\kern0pt}{\isacharparenleft}{\kern0pt}P{\isacharparenleft}{\kern0pt}X{\isacharcolon}{\kern0pt}{\isacharcolon}{\kern0pt}BrakeCaliper{\isacharparenright}{\kern0pt}{\isacharcolon}{\kern0pt}{\isacharcolon}{\kern0pt}BrakeComponent{\isacharparenright}{\kern0pt}{\isachardot}{\kern0pt}oclIsTypeOf{\isacharparenleft}{\kern0pt}BrakeComponent{\isacharparenright}{\kern0pt}{\isacharparenright}{\kern0pt}{\isachardoublequoteclose}\isadelimproof
\endisadelimproof
\isanewline}%
\SNIP{lemma:cp-OclIsTypeOfBrakeComponent-BrakeCaliper-BrakeComponent-2}{%
\isadelimproof
\ \ \endisadelimproof
\isatagproof
\isakeywordONE{by}\isamarkupfalse%
{\isacharparenleft}{\kern0pt}rule\ cpI{\isadigit{1}}{\isacharcomma}{\kern0pt}\ simp{\isacharunderscore}{\kern0pt}all\ add{\isacharcolon}{\kern0pt}\ OclIsTypeOf\isactrlsub B\isactrlsub r\isactrlsub a\isactrlsub k\isactrlsub e\isactrlsub C\isactrlsub o\isactrlsub m\isactrlsub p\isactrlsub o\isactrlsub n\isactrlsub e\isactrlsub n\isactrlsub t{\isacharunderscore}{\kern0pt}BrakeComponent{\isacharparenright}{\kern0pt}\endisatagproof
\isadelimproof
\endisadelimproof
}%
\SNIP{lemma:cp-OclIsTypeOfBrakeComponent-BrakeComponent-BrakeCaliper-0}{%
\setisabellecontext{Brake{\isacharunderscore}{\kern0pt}System}%
\isakeywordONE{lemma}\isamarkupfalse%
\ cp{\isacharunderscore}{\kern0pt}OclIsTypeOf\isactrlsub B\isactrlsub r\isactrlsub a\isactrlsub k\isactrlsub e\isactrlsub C\isactrlsub o\isactrlsub m\isactrlsub p\isactrlsub o\isactrlsub n\isactrlsub e\isactrlsub n\isactrlsub t{\isacharunderscore}{\kern0pt}BrakeComponent{\isacharunderscore}{\kern0pt}BrakeCaliper{\isacharcolon}{\kern0pt}\isanewline}%
\SNIP{lemma:cp-OclIsTypeOfBrakeComponent-BrakeComponent-BrakeCaliper-1}{%
\ \ {\isachardoublequoteopen}cp\ P\ {\isasymLongrightarrow}\ cp{\isacharparenleft}{\kern0pt}{\isasymlambda}X\ {\isachardot}{\kern0pt}{\isacharparenleft}{\kern0pt}P{\isacharparenleft}{\kern0pt}X{\isacharcolon}{\kern0pt}{\isacharcolon}{\kern0pt}BrakeComponent{\isacharparenright}{\kern0pt}{\isacharcolon}{\kern0pt}{\isacharcolon}{\kern0pt}BrakeCaliper{\isacharparenright}{\kern0pt}{\isachardot}{\kern0pt}oclIsTypeOf{\isacharparenleft}{\kern0pt}BrakeComponent{\isacharparenright}{\kern0pt}{\isacharparenright}{\kern0pt}{\isachardoublequoteclose}\isadelimproof
\endisadelimproof
\isanewline}%
\SNIP{lemma:cp-OclIsTypeOfBrakeComponent-BrakeComponent-BrakeCaliper-2}{%
\isadelimproof
\ \ \endisadelimproof
\isatagproof
\isakeywordONE{by}\isamarkupfalse%
{\isacharparenleft}{\kern0pt}rule\ cpI{\isadigit{1}}{\isacharcomma}{\kern0pt}\ simp{\isacharunderscore}{\kern0pt}all\ add{\isacharcolon}{\kern0pt}\ OclIsTypeOf\isactrlsub B\isactrlsub r\isactrlsub a\isactrlsub k\isactrlsub e\isactrlsub C\isactrlsub o\isactrlsub m\isactrlsub p\isactrlsub o\isactrlsub n\isactrlsub e\isactrlsub n\isactrlsub t{\isacharunderscore}{\kern0pt}BrakeCaliper{\isacharparenright}{\kern0pt}\endisatagproof
\isadelimproof
\endisadelimproof
}%
\SNIP{lemma:cp-OclIsTypeOfBrakeCaliper-BrakeComponent-BrakeCaliper-0}{%
\setisabellecontext{Brake{\isacharunderscore}{\kern0pt}System}%
\isakeywordONE{lemma}\isamarkupfalse%
\ cp{\isacharunderscore}{\kern0pt}OclIsTypeOf\isactrlsub B\isactrlsub r\isactrlsub a\isactrlsub k\isactrlsub e\isactrlsub C\isactrlsub a\isactrlsub l\isactrlsub i\isactrlsub p\isactrlsub e\isactrlsub r{\isacharunderscore}{\kern0pt}BrakeComponent{\isacharunderscore}{\kern0pt}BrakeCaliper{\isacharcolon}{\kern0pt}\isanewline}%
\SNIP{lemma:cp-OclIsTypeOfBrakeCaliper-BrakeComponent-BrakeCaliper-1}{%
\ \ {\isachardoublequoteopen}cp\ P\ {\isasymLongrightarrow}\ cp{\isacharparenleft}{\kern0pt}{\isasymlambda}X\ {\isachardot}{\kern0pt}{\isacharparenleft}{\kern0pt}P{\isacharparenleft}{\kern0pt}X{\isacharcolon}{\kern0pt}{\isacharcolon}{\kern0pt}BrakeComponent{\isacharparenright}{\kern0pt}{\isacharcolon}{\kern0pt}{\isacharcolon}{\kern0pt}BrakeCaliper{\isacharparenright}{\kern0pt}{\isachardot}{\kern0pt}oclIsTypeOf{\isacharparenleft}{\kern0pt}BrakeCaliper{\isacharparenright}{\kern0pt}{\isacharparenright}{\kern0pt}{\isachardoublequoteclose}\isadelimproof
\endisadelimproof
\isanewline}%
\SNIP{lemma:cp-OclIsTypeOfBrakeCaliper-BrakeComponent-BrakeCaliper-2}{%
\isadelimproof
\ \ \endisadelimproof
\isatagproof
\isakeywordONE{by}\isamarkupfalse%
{\isacharparenleft}{\kern0pt}rule\ cpI{\isadigit{1}}{\isacharcomma}{\kern0pt}\ simp{\isacharunderscore}{\kern0pt}all\ add{\isacharcolon}{\kern0pt}\ OclIsTypeOf\isactrlsub B\isactrlsub r\isactrlsub a\isactrlsub k\isactrlsub e\isactrlsub C\isactrlsub a\isactrlsub l\isactrlsub i\isactrlsub p\isactrlsub e\isactrlsub r{\isacharunderscore}{\kern0pt}BrakeCaliper{\isacharparenright}{\kern0pt}\endisatagproof
\isadelimproof
\endisadelimproof
}%
\SNIP{lemma:cp-OclIsTypeOfBrakeComponent-BrakeHose-BrakeHose-0}{%
\setisabellecontext{Brake{\isacharunderscore}{\kern0pt}System}%
\isakeywordONE{lemma}\isamarkupfalse%
\ cp{\isacharunderscore}{\kern0pt}OclIsTypeOf\isactrlsub B\isactrlsub r\isactrlsub a\isactrlsub k\isactrlsub e\isactrlsub C\isactrlsub o\isactrlsub m\isactrlsub p\isactrlsub o\isactrlsub n\isactrlsub e\isactrlsub n\isactrlsub t{\isacharunderscore}{\kern0pt}BrakeHose{\isacharunderscore}{\kern0pt}BrakeHose{\isacharcolon}{\kern0pt}\isanewline}%
\SNIP{lemma:cp-OclIsTypeOfBrakeComponent-BrakeHose-BrakeHose-1}{%
\ \ {\isachardoublequoteopen}cp\ P\ {\isasymLongrightarrow}\ cp{\isacharparenleft}{\kern0pt}{\isasymlambda}X\ {\isachardot}{\kern0pt}{\isacharparenleft}{\kern0pt}P{\isacharparenleft}{\kern0pt}X{\isacharcolon}{\kern0pt}{\isacharcolon}{\kern0pt}BrakeHose{\isacharparenright}{\kern0pt}{\isacharcolon}{\kern0pt}{\isacharcolon}{\kern0pt}BrakeHose{\isacharparenright}{\kern0pt}{\isachardot}{\kern0pt}oclIsTypeOf{\isacharparenleft}{\kern0pt}BrakeComponent{\isacharparenright}{\kern0pt}{\isacharparenright}{\kern0pt}{\isachardoublequoteclose}\isadelimproof
\endisadelimproof
\isanewline}%
\SNIP{lemma:cp-OclIsTypeOfBrakeComponent-BrakeHose-BrakeHose-2}{%
\isadelimproof
\ \ \endisadelimproof
\isatagproof
\isakeywordONE{by}\isamarkupfalse%
{\isacharparenleft}{\kern0pt}rule\ cpI{\isadigit{1}}{\isacharcomma}{\kern0pt}\ simp{\isacharunderscore}{\kern0pt}all\ add{\isacharcolon}{\kern0pt}\ OclIsTypeOf\isactrlsub B\isactrlsub r\isactrlsub a\isactrlsub k\isactrlsub e\isactrlsub C\isactrlsub o\isactrlsub m\isactrlsub p\isactrlsub o\isactrlsub n\isactrlsub e\isactrlsub n\isactrlsub t{\isacharunderscore}{\kern0pt}BrakeHose{\isacharparenright}{\kern0pt}\endisatagproof
\isadelimproof
\endisadelimproof
}%
\SNIP{lemma:cp-OclIsTypeOfBrakeComponent-BrakeHose-BrakeComponent-0}{%
\setisabellecontext{Brake{\isacharunderscore}{\kern0pt}System}%
\isakeywordONE{lemma}\isamarkupfalse%
\ cp{\isacharunderscore}{\kern0pt}OclIsTypeOf\isactrlsub B\isactrlsub r\isactrlsub a\isactrlsub k\isactrlsub e\isactrlsub C\isactrlsub o\isactrlsub m\isactrlsub p\isactrlsub o\isactrlsub n\isactrlsub e\isactrlsub n\isactrlsub t{\isacharunderscore}{\kern0pt}BrakeHose{\isacharunderscore}{\kern0pt}BrakeComponent{\isacharcolon}{\kern0pt}\isanewline}%
\SNIP{lemma:cp-OclIsTypeOfBrakeComponent-BrakeHose-BrakeComponent-1}{%
\ \ {\isachardoublequoteopen}cp\ P\ {\isasymLongrightarrow}\ cp{\isacharparenleft}{\kern0pt}{\isasymlambda}X\ {\isachardot}{\kern0pt}{\isacharparenleft}{\kern0pt}P{\isacharparenleft}{\kern0pt}X{\isacharcolon}{\kern0pt}{\isacharcolon}{\kern0pt}BrakeHose{\isacharparenright}{\kern0pt}{\isacharcolon}{\kern0pt}{\isacharcolon}{\kern0pt}BrakeComponent{\isacharparenright}{\kern0pt}{\isachardot}{\kern0pt}oclIsTypeOf{\isacharparenleft}{\kern0pt}BrakeComponent{\isacharparenright}{\kern0pt}{\isacharparenright}{\kern0pt}{\isachardoublequoteclose}\isadelimproof
\endisadelimproof
\isanewline}%
\SNIP{lemma:cp-OclIsTypeOfBrakeComponent-BrakeHose-BrakeComponent-2}{%
\isadelimproof
\ \ \endisadelimproof
\isatagproof
\isakeywordONE{by}\isamarkupfalse%
{\isacharparenleft}{\kern0pt}rule\ cpI{\isadigit{1}}{\isacharcomma}{\kern0pt}\ simp{\isacharunderscore}{\kern0pt}all\ add{\isacharcolon}{\kern0pt}\ OclIsTypeOf\isactrlsub B\isactrlsub r\isactrlsub a\isactrlsub k\isactrlsub e\isactrlsub C\isactrlsub o\isactrlsub m\isactrlsub p\isactrlsub o\isactrlsub n\isactrlsub e\isactrlsub n\isactrlsub t{\isacharunderscore}{\kern0pt}BrakeComponent{\isacharparenright}{\kern0pt}\endisatagproof
\isadelimproof
\endisadelimproof
}%
\SNIP{lemma:cp-OclIsTypeOfBrakeComponent-BrakeComponent-BrakeHose-0}{%
\setisabellecontext{Brake{\isacharunderscore}{\kern0pt}System}%
\isakeywordONE{lemma}\isamarkupfalse%
\ cp{\isacharunderscore}{\kern0pt}OclIsTypeOf\isactrlsub B\isactrlsub r\isactrlsub a\isactrlsub k\isactrlsub e\isactrlsub C\isactrlsub o\isactrlsub m\isactrlsub p\isactrlsub o\isactrlsub n\isactrlsub e\isactrlsub n\isactrlsub t{\isacharunderscore}{\kern0pt}BrakeComponent{\isacharunderscore}{\kern0pt}BrakeHose{\isacharcolon}{\kern0pt}\isanewline}%
\SNIP{lemma:cp-OclIsTypeOfBrakeComponent-BrakeComponent-BrakeHose-1}{%
\ \ {\isachardoublequoteopen}cp\ P\ {\isasymLongrightarrow}\ cp{\isacharparenleft}{\kern0pt}{\isasymlambda}X\ {\isachardot}{\kern0pt}{\isacharparenleft}{\kern0pt}P{\isacharparenleft}{\kern0pt}X{\isacharcolon}{\kern0pt}{\isacharcolon}{\kern0pt}BrakeComponent{\isacharparenright}{\kern0pt}{\isacharcolon}{\kern0pt}{\isacharcolon}{\kern0pt}BrakeHose{\isacharparenright}{\kern0pt}{\isachardot}{\kern0pt}oclIsTypeOf{\isacharparenleft}{\kern0pt}BrakeComponent{\isacharparenright}{\kern0pt}{\isacharparenright}{\kern0pt}{\isachardoublequoteclose}\isadelimproof
\endisadelimproof
\isanewline}%
\SNIP{lemma:cp-OclIsTypeOfBrakeComponent-BrakeComponent-BrakeHose-2}{%
\isadelimproof
\ \ \endisadelimproof
\isatagproof
\isakeywordONE{by}\isamarkupfalse%
{\isacharparenleft}{\kern0pt}rule\ cpI{\isadigit{1}}{\isacharcomma}{\kern0pt}\ simp{\isacharunderscore}{\kern0pt}all\ add{\isacharcolon}{\kern0pt}\ OclIsTypeOf\isactrlsub B\isactrlsub r\isactrlsub a\isactrlsub k\isactrlsub e\isactrlsub C\isactrlsub o\isactrlsub m\isactrlsub p\isactrlsub o\isactrlsub n\isactrlsub e\isactrlsub n\isactrlsub t{\isacharunderscore}{\kern0pt}BrakeHose{\isacharparenright}{\kern0pt}\endisatagproof
\isadelimproof
\endisadelimproof
}%
\SNIP{lemma:cp-OclIsTypeOfBrakeHose-BrakeComponent-BrakeHose-0}{%
\setisabellecontext{Brake{\isacharunderscore}{\kern0pt}System}%
\isakeywordONE{lemma}\isamarkupfalse%
\ cp{\isacharunderscore}{\kern0pt}OclIsTypeOf\isactrlsub B\isactrlsub r\isactrlsub a\isactrlsub k\isactrlsub e\isactrlsub H\isactrlsub o\isactrlsub s\isactrlsub e{\isacharunderscore}{\kern0pt}BrakeComponent{\isacharunderscore}{\kern0pt}BrakeHose{\isacharcolon}{\kern0pt}\isanewline}%
\SNIP{lemma:cp-OclIsTypeOfBrakeHose-BrakeComponent-BrakeHose-1}{%
\ \ {\isachardoublequoteopen}cp\ P\ {\isasymLongrightarrow}\ cp{\isacharparenleft}{\kern0pt}{\isasymlambda}X\ {\isachardot}{\kern0pt}{\isacharparenleft}{\kern0pt}P{\isacharparenleft}{\kern0pt}X{\isacharcolon}{\kern0pt}{\isacharcolon}{\kern0pt}BrakeComponent{\isacharparenright}{\kern0pt}{\isacharcolon}{\kern0pt}{\isacharcolon}{\kern0pt}BrakeHose{\isacharparenright}{\kern0pt}{\isachardot}{\kern0pt}oclIsTypeOf{\isacharparenleft}{\kern0pt}BrakeHose{\isacharparenright}{\kern0pt}{\isacharparenright}{\kern0pt}{\isachardoublequoteclose}\isadelimproof
\endisadelimproof
\isanewline}%
\SNIP{lemma:cp-OclIsTypeOfBrakeHose-BrakeComponent-BrakeHose-2}{%
\isadelimproof
\ \ \endisadelimproof
\isatagproof
\isakeywordONE{by}\isamarkupfalse%
{\isacharparenleft}{\kern0pt}rule\ cpI{\isadigit{1}}{\isacharcomma}{\kern0pt}\ simp{\isacharunderscore}{\kern0pt}all\ add{\isacharcolon}{\kern0pt}\ OclIsTypeOf\isactrlsub B\isactrlsub r\isactrlsub a\isactrlsub k\isactrlsub e\isactrlsub H\isactrlsub o\isactrlsub s\isactrlsub e{\isacharunderscore}{\kern0pt}BrakeHose{\isacharparenright}{\kern0pt}\endisatagproof
\isadelimproof
\endisadelimproof
}%
\SNIP{lemma:cp-OclIsTypeOfBrakeComponent-BrakeDisk-BrakeDisk-0}{%
\setisabellecontext{Brake{\isacharunderscore}{\kern0pt}System}%
\isakeywordONE{lemma}\isamarkupfalse%
\ cp{\isacharunderscore}{\kern0pt}OclIsTypeOf\isactrlsub B\isactrlsub r\isactrlsub a\isactrlsub k\isactrlsub e\isactrlsub C\isactrlsub o\isactrlsub m\isactrlsub p\isactrlsub o\isactrlsub n\isactrlsub e\isactrlsub n\isactrlsub t{\isacharunderscore}{\kern0pt}BrakeDisk{\isacharunderscore}{\kern0pt}BrakeDisk{\isacharcolon}{\kern0pt}\isanewline}%
\SNIP{lemma:cp-OclIsTypeOfBrakeComponent-BrakeDisk-BrakeDisk-1}{%
\ \ {\isachardoublequoteopen}cp\ P\ {\isasymLongrightarrow}\ cp{\isacharparenleft}{\kern0pt}{\isasymlambda}X\ {\isachardot}{\kern0pt}{\isacharparenleft}{\kern0pt}P{\isacharparenleft}{\kern0pt}X{\isacharcolon}{\kern0pt}{\isacharcolon}{\kern0pt}BrakeDisk{\isacharparenright}{\kern0pt}{\isacharcolon}{\kern0pt}{\isacharcolon}{\kern0pt}BrakeDisk{\isacharparenright}{\kern0pt}{\isachardot}{\kern0pt}oclIsTypeOf{\isacharparenleft}{\kern0pt}BrakeComponent{\isacharparenright}{\kern0pt}{\isacharparenright}{\kern0pt}{\isachardoublequoteclose}\isadelimproof
\endisadelimproof
\isanewline}%
\SNIP{lemma:cp-OclIsTypeOfBrakeComponent-BrakeDisk-BrakeDisk-2}{%
\isadelimproof
\ \ \endisadelimproof
\isatagproof
\isakeywordONE{by}\isamarkupfalse%
{\isacharparenleft}{\kern0pt}rule\ cpI{\isadigit{1}}{\isacharcomma}{\kern0pt}\ simp{\isacharunderscore}{\kern0pt}all\ add{\isacharcolon}{\kern0pt}\ OclIsTypeOf\isactrlsub B\isactrlsub r\isactrlsub a\isactrlsub k\isactrlsub e\isactrlsub C\isactrlsub o\isactrlsub m\isactrlsub p\isactrlsub o\isactrlsub n\isactrlsub e\isactrlsub n\isactrlsub t{\isacharunderscore}{\kern0pt}BrakeDisk{\isacharparenright}{\kern0pt}\endisatagproof
\isadelimproof
\endisadelimproof
}%
\SNIP{lemma:cp-OclIsTypeOfBrakeComponent-BrakeDisk-BrakeComponent-0}{%
\setisabellecontext{Brake{\isacharunderscore}{\kern0pt}System}%
\isakeywordONE{lemma}\isamarkupfalse%
\ cp{\isacharunderscore}{\kern0pt}OclIsTypeOf\isactrlsub B\isactrlsub r\isactrlsub a\isactrlsub k\isactrlsub e\isactrlsub C\isactrlsub o\isactrlsub m\isactrlsub p\isactrlsub o\isactrlsub n\isactrlsub e\isactrlsub n\isactrlsub t{\isacharunderscore}{\kern0pt}BrakeDisk{\isacharunderscore}{\kern0pt}BrakeComponent{\isacharcolon}{\kern0pt}\isanewline}%
\SNIP{lemma:cp-OclIsTypeOfBrakeComponent-BrakeDisk-BrakeComponent-1}{%
\ \ {\isachardoublequoteopen}cp\ P\ {\isasymLongrightarrow}\ cp{\isacharparenleft}{\kern0pt}{\isasymlambda}X\ {\isachardot}{\kern0pt}{\isacharparenleft}{\kern0pt}P{\isacharparenleft}{\kern0pt}X{\isacharcolon}{\kern0pt}{\isacharcolon}{\kern0pt}BrakeDisk{\isacharparenright}{\kern0pt}{\isacharcolon}{\kern0pt}{\isacharcolon}{\kern0pt}BrakeComponent{\isacharparenright}{\kern0pt}{\isachardot}{\kern0pt}oclIsTypeOf{\isacharparenleft}{\kern0pt}BrakeComponent{\isacharparenright}{\kern0pt}{\isacharparenright}{\kern0pt}{\isachardoublequoteclose}\isadelimproof
\endisadelimproof
\isanewline}%
\SNIP{lemma:cp-OclIsTypeOfBrakeComponent-BrakeDisk-BrakeComponent-2}{%
\isadelimproof
\ \ \endisadelimproof
\isatagproof
\isakeywordONE{by}\isamarkupfalse%
{\isacharparenleft}{\kern0pt}rule\ cpI{\isadigit{1}}{\isacharcomma}{\kern0pt}\ simp{\isacharunderscore}{\kern0pt}all\ add{\isacharcolon}{\kern0pt}\ OclIsTypeOf\isactrlsub B\isactrlsub r\isactrlsub a\isactrlsub k\isactrlsub e\isactrlsub C\isactrlsub o\isactrlsub m\isactrlsub p\isactrlsub o\isactrlsub n\isactrlsub e\isactrlsub n\isactrlsub t{\isacharunderscore}{\kern0pt}BrakeComponent{\isacharparenright}{\kern0pt}\endisatagproof
\isadelimproof
\endisadelimproof
}%
\SNIP{lemma:cp-OclIsTypeOfBrakeComponent-BrakeComponent-BrakeDisk-0}{%
\setisabellecontext{Brake{\isacharunderscore}{\kern0pt}System}%
\isakeywordONE{lemma}\isamarkupfalse%
\ cp{\isacharunderscore}{\kern0pt}OclIsTypeOf\isactrlsub B\isactrlsub r\isactrlsub a\isactrlsub k\isactrlsub e\isactrlsub C\isactrlsub o\isactrlsub m\isactrlsub p\isactrlsub o\isactrlsub n\isactrlsub e\isactrlsub n\isactrlsub t{\isacharunderscore}{\kern0pt}BrakeComponent{\isacharunderscore}{\kern0pt}BrakeDisk{\isacharcolon}{\kern0pt}\isanewline}%
\SNIP{lemma:cp-OclIsTypeOfBrakeComponent-BrakeComponent-BrakeDisk-1}{%
\ \ {\isachardoublequoteopen}cp\ P\ {\isasymLongrightarrow}\ cp{\isacharparenleft}{\kern0pt}{\isasymlambda}X\ {\isachardot}{\kern0pt}{\isacharparenleft}{\kern0pt}P{\isacharparenleft}{\kern0pt}X{\isacharcolon}{\kern0pt}{\isacharcolon}{\kern0pt}BrakeComponent{\isacharparenright}{\kern0pt}{\isacharcolon}{\kern0pt}{\isacharcolon}{\kern0pt}BrakeDisk{\isacharparenright}{\kern0pt}{\isachardot}{\kern0pt}oclIsTypeOf{\isacharparenleft}{\kern0pt}BrakeComponent{\isacharparenright}{\kern0pt}{\isacharparenright}{\kern0pt}{\isachardoublequoteclose}\isadelimproof
\endisadelimproof
\isanewline}%
\SNIP{lemma:cp-OclIsTypeOfBrakeComponent-BrakeComponent-BrakeDisk-2}{%
\isadelimproof
\ \ \endisadelimproof
\isatagproof
\isakeywordONE{by}\isamarkupfalse%
{\isacharparenleft}{\kern0pt}rule\ cpI{\isadigit{1}}{\isacharcomma}{\kern0pt}\ simp{\isacharunderscore}{\kern0pt}all\ add{\isacharcolon}{\kern0pt}\ OclIsTypeOf\isactrlsub B\isactrlsub r\isactrlsub a\isactrlsub k\isactrlsub e\isactrlsub C\isactrlsub o\isactrlsub m\isactrlsub p\isactrlsub o\isactrlsub n\isactrlsub e\isactrlsub n\isactrlsub t{\isacharunderscore}{\kern0pt}BrakeDisk{\isacharparenright}{\kern0pt}\endisatagproof
\isadelimproof
\endisadelimproof
}%
\SNIP{lemma:cp-OclIsTypeOfBrakeDisk-BrakeComponent-BrakeDisk-0}{%
\setisabellecontext{Brake{\isacharunderscore}{\kern0pt}System}%
\isakeywordONE{lemma}\isamarkupfalse%
\ cp{\isacharunderscore}{\kern0pt}OclIsTypeOf\isactrlsub B\isactrlsub r\isactrlsub a\isactrlsub k\isactrlsub e\isactrlsub D\isactrlsub i\isactrlsub s\isactrlsub k{\isacharunderscore}{\kern0pt}BrakeComponent{\isacharunderscore}{\kern0pt}BrakeDisk{\isacharcolon}{\kern0pt}\isanewline}%
\SNIP{lemma:cp-OclIsTypeOfBrakeDisk-BrakeComponent-BrakeDisk-1}{%
\ \ {\isachardoublequoteopen}cp\ P\ {\isasymLongrightarrow}\ cp{\isacharparenleft}{\kern0pt}{\isasymlambda}X\ {\isachardot}{\kern0pt}{\isacharparenleft}{\kern0pt}P{\isacharparenleft}{\kern0pt}X{\isacharcolon}{\kern0pt}{\isacharcolon}{\kern0pt}BrakeComponent{\isacharparenright}{\kern0pt}{\isacharcolon}{\kern0pt}{\isacharcolon}{\kern0pt}BrakeDisk{\isacharparenright}{\kern0pt}{\isachardot}{\kern0pt}oclIsTypeOf{\isacharparenleft}{\kern0pt}BrakeDisk{\isacharparenright}{\kern0pt}{\isacharparenright}{\kern0pt}{\isachardoublequoteclose}\isadelimproof
\endisadelimproof
\isanewline}%
\SNIP{lemma:cp-OclIsTypeOfBrakeDisk-BrakeComponent-BrakeDisk-2}{%
\isadelimproof
\ \ \endisadelimproof
\isatagproof
\isakeywordONE{by}\isamarkupfalse%
{\isacharparenleft}{\kern0pt}rule\ cpI{\isadigit{1}}{\isacharcomma}{\kern0pt}\ simp{\isacharunderscore}{\kern0pt}all\ add{\isacharcolon}{\kern0pt}\ OclIsTypeOf\isactrlsub B\isactrlsub r\isactrlsub a\isactrlsub k\isactrlsub e\isactrlsub D\isactrlsub i\isactrlsub s\isactrlsub k{\isacharunderscore}{\kern0pt}BrakeDisk{\isacharparenright}{\kern0pt}\endisatagproof
\isadelimproof
\endisadelimproof
}%
\SNIP{lemma:cp-OclIsTypeOfBrakeComponent-BrakePad-BrakePad-0}{%
\setisabellecontext{Brake{\isacharunderscore}{\kern0pt}System}%
\isakeywordONE{lemma}\isamarkupfalse%
\ cp{\isacharunderscore}{\kern0pt}OclIsTypeOf\isactrlsub B\isactrlsub r\isactrlsub a\isactrlsub k\isactrlsub e\isactrlsub C\isactrlsub o\isactrlsub m\isactrlsub p\isactrlsub o\isactrlsub n\isactrlsub e\isactrlsub n\isactrlsub t{\isacharunderscore}{\kern0pt}BrakePad{\isacharunderscore}{\kern0pt}BrakePad{\isacharcolon}{\kern0pt}\isanewline}%
\SNIP{lemma:cp-OclIsTypeOfBrakeComponent-BrakePad-BrakePad-1}{%
\ \ {\isachardoublequoteopen}cp\ P\ {\isasymLongrightarrow}\ cp{\isacharparenleft}{\kern0pt}{\isasymlambda}X\ {\isachardot}{\kern0pt}{\isacharparenleft}{\kern0pt}P{\isacharparenleft}{\kern0pt}X{\isacharcolon}{\kern0pt}{\isacharcolon}{\kern0pt}BrakePad{\isacharparenright}{\kern0pt}{\isacharcolon}{\kern0pt}{\isacharcolon}{\kern0pt}BrakePad{\isacharparenright}{\kern0pt}{\isachardot}{\kern0pt}oclIsTypeOf{\isacharparenleft}{\kern0pt}BrakeComponent{\isacharparenright}{\kern0pt}{\isacharparenright}{\kern0pt}{\isachardoublequoteclose}\isadelimproof
\endisadelimproof
\isanewline}%
\SNIP{lemma:cp-OclIsTypeOfBrakeComponent-BrakePad-BrakePad-2}{%
\isadelimproof
\ \ \endisadelimproof
\isatagproof
\isakeywordONE{by}\isamarkupfalse%
{\isacharparenleft}{\kern0pt}rule\ cpI{\isadigit{1}}{\isacharcomma}{\kern0pt}\ simp{\isacharunderscore}{\kern0pt}all\ add{\isacharcolon}{\kern0pt}\ OclIsTypeOf\isactrlsub B\isactrlsub r\isactrlsub a\isactrlsub k\isactrlsub e\isactrlsub C\isactrlsub o\isactrlsub m\isactrlsub p\isactrlsub o\isactrlsub n\isactrlsub e\isactrlsub n\isactrlsub t{\isacharunderscore}{\kern0pt}BrakePad{\isacharparenright}{\kern0pt}\endisatagproof
\isadelimproof
\endisadelimproof
}%
\SNIP{lemma:cp-OclIsTypeOfBrakeComponent-BrakePad-BrakeComponent-0}{%
\setisabellecontext{Brake{\isacharunderscore}{\kern0pt}System}%
\isakeywordONE{lemma}\isamarkupfalse%
\ cp{\isacharunderscore}{\kern0pt}OclIsTypeOf\isactrlsub B\isactrlsub r\isactrlsub a\isactrlsub k\isactrlsub e\isactrlsub C\isactrlsub o\isactrlsub m\isactrlsub p\isactrlsub o\isactrlsub n\isactrlsub e\isactrlsub n\isactrlsub t{\isacharunderscore}{\kern0pt}BrakePad{\isacharunderscore}{\kern0pt}BrakeComponent{\isacharcolon}{\kern0pt}\isanewline}%
\SNIP{lemma:cp-OclIsTypeOfBrakeComponent-BrakePad-BrakeComponent-1}{%
\ \ {\isachardoublequoteopen}cp\ P\ {\isasymLongrightarrow}\ cp{\isacharparenleft}{\kern0pt}{\isasymlambda}X\ {\isachardot}{\kern0pt}{\isacharparenleft}{\kern0pt}P{\isacharparenleft}{\kern0pt}X{\isacharcolon}{\kern0pt}{\isacharcolon}{\kern0pt}BrakePad{\isacharparenright}{\kern0pt}{\isacharcolon}{\kern0pt}{\isacharcolon}{\kern0pt}BrakeComponent{\isacharparenright}{\kern0pt}{\isachardot}{\kern0pt}oclIsTypeOf{\isacharparenleft}{\kern0pt}BrakeComponent{\isacharparenright}{\kern0pt}{\isacharparenright}{\kern0pt}{\isachardoublequoteclose}\isadelimproof
\endisadelimproof
\isanewline}%
\SNIP{lemma:cp-OclIsTypeOfBrakeComponent-BrakePad-BrakeComponent-2}{%
\isadelimproof
\ \ \endisadelimproof
\isatagproof
\isakeywordONE{by}\isamarkupfalse%
{\isacharparenleft}{\kern0pt}rule\ cpI{\isadigit{1}}{\isacharcomma}{\kern0pt}\ simp{\isacharunderscore}{\kern0pt}all\ add{\isacharcolon}{\kern0pt}\ OclIsTypeOf\isactrlsub B\isactrlsub r\isactrlsub a\isactrlsub k\isactrlsub e\isactrlsub C\isactrlsub o\isactrlsub m\isactrlsub p\isactrlsub o\isactrlsub n\isactrlsub e\isactrlsub n\isactrlsub t{\isacharunderscore}{\kern0pt}BrakeComponent{\isacharparenright}{\kern0pt}\endisatagproof
\isadelimproof
\endisadelimproof
}%
\SNIP{lemma:cp-OclIsTypeOfBrakeComponent-BrakeComponent-BrakePad-0}{%
\setisabellecontext{Brake{\isacharunderscore}{\kern0pt}System}%
\isakeywordONE{lemma}\isamarkupfalse%
\ cp{\isacharunderscore}{\kern0pt}OclIsTypeOf\isactrlsub B\isactrlsub r\isactrlsub a\isactrlsub k\isactrlsub e\isactrlsub C\isactrlsub o\isactrlsub m\isactrlsub p\isactrlsub o\isactrlsub n\isactrlsub e\isactrlsub n\isactrlsub t{\isacharunderscore}{\kern0pt}BrakeComponent{\isacharunderscore}{\kern0pt}BrakePad{\isacharcolon}{\kern0pt}\isanewline}%
\SNIP{lemma:cp-OclIsTypeOfBrakeComponent-BrakeComponent-BrakePad-1}{%
\ \ {\isachardoublequoteopen}cp\ P\ {\isasymLongrightarrow}\ cp{\isacharparenleft}{\kern0pt}{\isasymlambda}X\ {\isachardot}{\kern0pt}{\isacharparenleft}{\kern0pt}P{\isacharparenleft}{\kern0pt}X{\isacharcolon}{\kern0pt}{\isacharcolon}{\kern0pt}BrakeComponent{\isacharparenright}{\kern0pt}{\isacharcolon}{\kern0pt}{\isacharcolon}{\kern0pt}BrakePad{\isacharparenright}{\kern0pt}{\isachardot}{\kern0pt}oclIsTypeOf{\isacharparenleft}{\kern0pt}BrakeComponent{\isacharparenright}{\kern0pt}{\isacharparenright}{\kern0pt}{\isachardoublequoteclose}\isadelimproof
\endisadelimproof
\isanewline}%
\SNIP{lemma:cp-OclIsTypeOfBrakeComponent-BrakeComponent-BrakePad-2}{%
\isadelimproof
\ \ \endisadelimproof
\isatagproof
\isakeywordONE{by}\isamarkupfalse%
{\isacharparenleft}{\kern0pt}rule\ cpI{\isadigit{1}}{\isacharcomma}{\kern0pt}\ simp{\isacharunderscore}{\kern0pt}all\ add{\isacharcolon}{\kern0pt}\ OclIsTypeOf\isactrlsub B\isactrlsub r\isactrlsub a\isactrlsub k\isactrlsub e\isactrlsub C\isactrlsub o\isactrlsub m\isactrlsub p\isactrlsub o\isactrlsub n\isactrlsub e\isactrlsub n\isactrlsub t{\isacharunderscore}{\kern0pt}BrakePad{\isacharparenright}{\kern0pt}\endisatagproof
\isadelimproof
\endisadelimproof
}%
\SNIP{lemma:cp-OclIsTypeOfBrakePad-BrakeComponent-BrakePad-0}{%
\setisabellecontext{Brake{\isacharunderscore}{\kern0pt}System}%
\isakeywordONE{lemma}\isamarkupfalse%
\ cp{\isacharunderscore}{\kern0pt}OclIsTypeOf\isactrlsub B\isactrlsub r\isactrlsub a\isactrlsub k\isactrlsub e\isactrlsub P\isactrlsub a\isactrlsub d{\isacharunderscore}{\kern0pt}BrakeComponent{\isacharunderscore}{\kern0pt}BrakePad{\isacharcolon}{\kern0pt}\isanewline}%
\SNIP{lemma:cp-OclIsTypeOfBrakePad-BrakeComponent-BrakePad-1}{%
\ \ {\isachardoublequoteopen}cp\ P\ {\isasymLongrightarrow}\ cp{\isacharparenleft}{\kern0pt}{\isasymlambda}X\ {\isachardot}{\kern0pt}{\isacharparenleft}{\kern0pt}P{\isacharparenleft}{\kern0pt}X{\isacharcolon}{\kern0pt}{\isacharcolon}{\kern0pt}BrakeComponent{\isacharparenright}{\kern0pt}{\isacharcolon}{\kern0pt}{\isacharcolon}{\kern0pt}BrakePad{\isacharparenright}{\kern0pt}{\isachardot}{\kern0pt}oclIsTypeOf{\isacharparenleft}{\kern0pt}BrakePad{\isacharparenright}{\kern0pt}{\isacharparenright}{\kern0pt}{\isachardoublequoteclose}\isadelimproof
\endisadelimproof
\isanewline}%
\SNIP{lemma:cp-OclIsTypeOfBrakePad-BrakeComponent-BrakePad-2}{%
\isadelimproof
\ \ \endisadelimproof
\isatagproof
\isakeywordONE{by}\isamarkupfalse%
{\isacharparenleft}{\kern0pt}rule\ cpI{\isadigit{1}}{\isacharcomma}{\kern0pt}\ simp{\isacharunderscore}{\kern0pt}all\ add{\isacharcolon}{\kern0pt}\ OclIsTypeOf\isactrlsub B\isactrlsub r\isactrlsub a\isactrlsub k\isactrlsub e\isactrlsub P\isactrlsub a\isactrlsub d{\isacharunderscore}{\kern0pt}BrakePad{\isacharparenright}{\kern0pt}\endisatagproof
\isadelimproof
\endisadelimproof
}%
\SNIP{lemma:cp-OclIsTypeOfParameter-NumericParameter-NumericParameter-0}{%
\setisabellecontext{Brake{\isacharunderscore}{\kern0pt}System}%
\isakeywordONE{lemma}\isamarkupfalse%
\ cp{\isacharunderscore}{\kern0pt}OclIsTypeOf\isactrlsub P\isactrlsub a\isactrlsub r\isactrlsub a\isactrlsub m\isactrlsub e\isactrlsub t\isactrlsub e\isactrlsub r{\isacharunderscore}{\kern0pt}NumericParameter{\isacharunderscore}{\kern0pt}NumericParameter{\isacharcolon}{\kern0pt}\isanewline}%
\SNIP{lemma:cp-OclIsTypeOfParameter-NumericParameter-NumericParameter-1}{%
\ \ {\isachardoublequoteopen}cp\ P\ {\isasymLongrightarrow}\ cp{\isacharparenleft}{\kern0pt}{\isasymlambda}X\ {\isachardot}{\kern0pt}{\isacharparenleft}{\kern0pt}P{\isacharparenleft}{\kern0pt}X{\isacharcolon}{\kern0pt}{\isacharcolon}{\kern0pt}NumericParameter{\isacharparenright}{\kern0pt}{\isacharcolon}{\kern0pt}{\isacharcolon}{\kern0pt}NumericParameter{\isacharparenright}{\kern0pt}{\isachardot}{\kern0pt}oclIsTypeOf{\isacharparenleft}{\kern0pt}Parameter{\isacharparenright}{\kern0pt}{\isacharparenright}{\kern0pt}{\isachardoublequoteclose}\isadelimproof
\endisadelimproof
\isanewline}%
\SNIP{lemma:cp-OclIsTypeOfParameter-NumericParameter-NumericParameter-2}{%
\isadelimproof
\ \ \endisadelimproof
\isatagproof
\isakeywordONE{by}\isamarkupfalse%
{\isacharparenleft}{\kern0pt}rule\ cpI{\isadigit{1}}{\isacharcomma}{\kern0pt}\ simp{\isacharunderscore}{\kern0pt}all\ add{\isacharcolon}{\kern0pt}\ OclIsTypeOf\isactrlsub P\isactrlsub a\isactrlsub r\isactrlsub a\isactrlsub m\isactrlsub e\isactrlsub t\isactrlsub e\isactrlsub r{\isacharunderscore}{\kern0pt}NumericParameter{\isacharparenright}{\kern0pt}\endisatagproof
\isadelimproof
\endisadelimproof
}%
\SNIP{lemma:cp-OclIsTypeOfParameter-NumericParameter-Parameter-0}{%
\setisabellecontext{Brake{\isacharunderscore}{\kern0pt}System}%
\isakeywordONE{lemma}\isamarkupfalse%
\ cp{\isacharunderscore}{\kern0pt}OclIsTypeOf\isactrlsub P\isactrlsub a\isactrlsub r\isactrlsub a\isactrlsub m\isactrlsub e\isactrlsub t\isactrlsub e\isactrlsub r{\isacharunderscore}{\kern0pt}NumericParameter{\isacharunderscore}{\kern0pt}Parameter{\isacharcolon}{\kern0pt}\isanewline}%
\SNIP{lemma:cp-OclIsTypeOfParameter-NumericParameter-Parameter-1}{%
\ \ {\isachardoublequoteopen}cp\ P\ {\isasymLongrightarrow}\ cp{\isacharparenleft}{\kern0pt}{\isasymlambda}X\ {\isachardot}{\kern0pt}{\isacharparenleft}{\kern0pt}P{\isacharparenleft}{\kern0pt}X{\isacharcolon}{\kern0pt}{\isacharcolon}{\kern0pt}NumericParameter{\isacharparenright}{\kern0pt}{\isacharcolon}{\kern0pt}{\isacharcolon}{\kern0pt}Parameter{\isacharparenright}{\kern0pt}{\isachardot}{\kern0pt}oclIsTypeOf{\isacharparenleft}{\kern0pt}Parameter{\isacharparenright}{\kern0pt}{\isacharparenright}{\kern0pt}{\isachardoublequoteclose}\isadelimproof
\endisadelimproof
\isanewline}%
\SNIP{lemma:cp-OclIsTypeOfParameter-NumericParameter-Parameter-2}{%
\isadelimproof
\ \ \endisadelimproof
\isatagproof
\isakeywordONE{by}\isamarkupfalse%
{\isacharparenleft}{\kern0pt}rule\ cpI{\isadigit{1}}{\isacharcomma}{\kern0pt}\ simp{\isacharunderscore}{\kern0pt}all\ add{\isacharcolon}{\kern0pt}\ OclIsTypeOf\isactrlsub P\isactrlsub a\isactrlsub r\isactrlsub a\isactrlsub m\isactrlsub e\isactrlsub t\isactrlsub e\isactrlsub r{\isacharunderscore}{\kern0pt}Parameter{\isacharparenright}{\kern0pt}\endisatagproof
\isadelimproof
\endisadelimproof
}%
\SNIP{lemma:cp-OclIsTypeOfParameter-Parameter-NumericParameter-0}{%
\setisabellecontext{Brake{\isacharunderscore}{\kern0pt}System}%
\isakeywordONE{lemma}\isamarkupfalse%
\ cp{\isacharunderscore}{\kern0pt}OclIsTypeOf\isactrlsub P\isactrlsub a\isactrlsub r\isactrlsub a\isactrlsub m\isactrlsub e\isactrlsub t\isactrlsub e\isactrlsub r{\isacharunderscore}{\kern0pt}Parameter{\isacharunderscore}{\kern0pt}NumericParameter{\isacharcolon}{\kern0pt}\isanewline}%
\SNIP{lemma:cp-OclIsTypeOfParameter-Parameter-NumericParameter-1}{%
\ \ {\isachardoublequoteopen}cp\ P\ {\isasymLongrightarrow}\ cp{\isacharparenleft}{\kern0pt}{\isasymlambda}X\ {\isachardot}{\kern0pt}{\isacharparenleft}{\kern0pt}P{\isacharparenleft}{\kern0pt}X{\isacharcolon}{\kern0pt}{\isacharcolon}{\kern0pt}Parameter{\isacharparenright}{\kern0pt}{\isacharcolon}{\kern0pt}{\isacharcolon}{\kern0pt}NumericParameter{\isacharparenright}{\kern0pt}{\isachardot}{\kern0pt}oclIsTypeOf{\isacharparenleft}{\kern0pt}Parameter{\isacharparenright}{\kern0pt}{\isacharparenright}{\kern0pt}{\isachardoublequoteclose}\isadelimproof
\endisadelimproof
\isanewline}%
\SNIP{lemma:cp-OclIsTypeOfParameter-Parameter-NumericParameter-2}{%
\isadelimproof
\ \ \endisadelimproof
\isatagproof
\isakeywordONE{by}\isamarkupfalse%
{\isacharparenleft}{\kern0pt}rule\ cpI{\isadigit{1}}{\isacharcomma}{\kern0pt}\ simp{\isacharunderscore}{\kern0pt}all\ add{\isacharcolon}{\kern0pt}\ OclIsTypeOf\isactrlsub P\isactrlsub a\isactrlsub r\isactrlsub a\isactrlsub m\isactrlsub e\isactrlsub t\isactrlsub e\isactrlsub r{\isacharunderscore}{\kern0pt}NumericParameter{\isacharparenright}{\kern0pt}\endisatagproof
\isadelimproof
\endisadelimproof
}%
\SNIP{lemma:cp-OclIsTypeOfNumericParameter-Parameter-NumericParameter-0}{%
\setisabellecontext{Brake{\isacharunderscore}{\kern0pt}System}%
\isakeywordONE{lemma}\isamarkupfalse%
\ cp{\isacharunderscore}{\kern0pt}OclIsTypeOf\isactrlsub N\isactrlsub u\isactrlsub m\isactrlsub e\isactrlsub r\isactrlsub i\isactrlsub c\isactrlsub P\isactrlsub a\isactrlsub r\isactrlsub a\isactrlsub m\isactrlsub e\isactrlsub t\isactrlsub e\isactrlsub r{\isacharunderscore}{\kern0pt}Parameter{\isacharunderscore}{\kern0pt}NumericParameter{\isacharcolon}{\kern0pt}\isanewline}%
\SNIP{lemma:cp-OclIsTypeOfNumericParameter-Parameter-NumericParameter-1}{%
\ \ {\isachardoublequoteopen}cp\ P\ {\isasymLongrightarrow}\ cp{\isacharparenleft}{\kern0pt}{\isasymlambda}X\ {\isachardot}{\kern0pt}{\isacharparenleft}{\kern0pt}P{\isacharparenleft}{\kern0pt}X{\isacharcolon}{\kern0pt}{\isacharcolon}{\kern0pt}Parameter{\isacharparenright}{\kern0pt}{\isacharcolon}{\kern0pt}{\isacharcolon}{\kern0pt}NumericParameter{\isacharparenright}{\kern0pt}{\isachardot}{\kern0pt}oclIsTypeOf{\isacharparenleft}{\kern0pt}NumericParameter{\isacharparenright}{\kern0pt}{\isacharparenright}{\kern0pt}{\isachardoublequoteclose}\isadelimproof
\endisadelimproof
\isanewline}%
\SNIP{lemma:cp-OclIsTypeOfNumericParameter-Parameter-NumericParameter-2}{%
\isadelimproof
\ \ \endisadelimproof
\isatagproof
\isakeywordONE{by}\isamarkupfalse%
{\isacharparenleft}{\kern0pt}rule\ cpI{\isadigit{1}}{\isacharcomma}{\kern0pt}\ simp{\isacharunderscore}{\kern0pt}all\ add{\isacharcolon}{\kern0pt}\ OclIsTypeOf\isactrlsub N\isactrlsub u\isactrlsub m\isactrlsub e\isactrlsub r\isactrlsub i\isactrlsub c\isactrlsub P\isactrlsub a\isactrlsub r\isactrlsub a\isactrlsub m\isactrlsub e\isactrlsub t\isactrlsub e\isactrlsub r{\isacharunderscore}{\kern0pt}NumericParameter{\isacharparenright}{\kern0pt}\endisatagproof
\isadelimproof
\endisadelimproof
}%
\SNIP{lemma:cp-OclIsTypeOfParameter-StringParameter-StringParameter-0}{%
\setisabellecontext{Brake{\isacharunderscore}{\kern0pt}System}%
\isakeywordONE{lemma}\isamarkupfalse%
\ cp{\isacharunderscore}{\kern0pt}OclIsTypeOf\isactrlsub P\isactrlsub a\isactrlsub r\isactrlsub a\isactrlsub m\isactrlsub e\isactrlsub t\isactrlsub e\isactrlsub r{\isacharunderscore}{\kern0pt}StringParameter{\isacharunderscore}{\kern0pt}StringParameter{\isacharcolon}{\kern0pt}\isanewline}%
\SNIP{lemma:cp-OclIsTypeOfParameter-StringParameter-StringParameter-1}{%
\ \ {\isachardoublequoteopen}cp\ P\ {\isasymLongrightarrow}\ cp{\isacharparenleft}{\kern0pt}{\isasymlambda}X\ {\isachardot}{\kern0pt}{\isacharparenleft}{\kern0pt}P{\isacharparenleft}{\kern0pt}X{\isacharcolon}{\kern0pt}{\isacharcolon}{\kern0pt}StringParameter{\isacharparenright}{\kern0pt}{\isacharcolon}{\kern0pt}{\isacharcolon}{\kern0pt}StringParameter{\isacharparenright}{\kern0pt}{\isachardot}{\kern0pt}oclIsTypeOf{\isacharparenleft}{\kern0pt}Parameter{\isacharparenright}{\kern0pt}{\isacharparenright}{\kern0pt}{\isachardoublequoteclose}\isadelimproof
\endisadelimproof
\isanewline}%
\SNIP{lemma:cp-OclIsTypeOfParameter-StringParameter-StringParameter-2}{%
\isadelimproof
\ \ \endisadelimproof
\isatagproof
\isakeywordONE{by}\isamarkupfalse%
{\isacharparenleft}{\kern0pt}rule\ cpI{\isadigit{1}}{\isacharcomma}{\kern0pt}\ simp{\isacharunderscore}{\kern0pt}all\ add{\isacharcolon}{\kern0pt}\ OclIsTypeOf\isactrlsub P\isactrlsub a\isactrlsub r\isactrlsub a\isactrlsub m\isactrlsub e\isactrlsub t\isactrlsub e\isactrlsub r{\isacharunderscore}{\kern0pt}StringParameter{\isacharparenright}{\kern0pt}\endisatagproof
\isadelimproof
\endisadelimproof
}%
\SNIP{lemma:cp-OclIsTypeOfParameter-StringParameter-Parameter-0}{%
\setisabellecontext{Brake{\isacharunderscore}{\kern0pt}System}%
\isakeywordONE{lemma}\isamarkupfalse%
\ cp{\isacharunderscore}{\kern0pt}OclIsTypeOf\isactrlsub P\isactrlsub a\isactrlsub r\isactrlsub a\isactrlsub m\isactrlsub e\isactrlsub t\isactrlsub e\isactrlsub r{\isacharunderscore}{\kern0pt}StringParameter{\isacharunderscore}{\kern0pt}Parameter{\isacharcolon}{\kern0pt}\isanewline}%
\SNIP{lemma:cp-OclIsTypeOfParameter-StringParameter-Parameter-1}{%
\ \ {\isachardoublequoteopen}cp\ P\ {\isasymLongrightarrow}\ cp{\isacharparenleft}{\kern0pt}{\isasymlambda}X\ {\isachardot}{\kern0pt}{\isacharparenleft}{\kern0pt}P{\isacharparenleft}{\kern0pt}X{\isacharcolon}{\kern0pt}{\isacharcolon}{\kern0pt}StringParameter{\isacharparenright}{\kern0pt}{\isacharcolon}{\kern0pt}{\isacharcolon}{\kern0pt}Parameter{\isacharparenright}{\kern0pt}{\isachardot}{\kern0pt}oclIsTypeOf{\isacharparenleft}{\kern0pt}Parameter{\isacharparenright}{\kern0pt}{\isacharparenright}{\kern0pt}{\isachardoublequoteclose}\isadelimproof
\endisadelimproof
\isanewline}%
\SNIP{lemma:cp-OclIsTypeOfParameter-StringParameter-Parameter-2}{%
\isadelimproof
\ \ \endisadelimproof
\isatagproof
\isakeywordONE{by}\isamarkupfalse%
{\isacharparenleft}{\kern0pt}rule\ cpI{\isadigit{1}}{\isacharcomma}{\kern0pt}\ simp{\isacharunderscore}{\kern0pt}all\ add{\isacharcolon}{\kern0pt}\ OclIsTypeOf\isactrlsub P\isactrlsub a\isactrlsub r\isactrlsub a\isactrlsub m\isactrlsub e\isactrlsub t\isactrlsub e\isactrlsub r{\isacharunderscore}{\kern0pt}Parameter{\isacharparenright}{\kern0pt}\endisatagproof
\isadelimproof
\endisadelimproof
}%
\SNIP{lemma:cp-OclIsTypeOfParameter-Parameter-StringParameter-0}{%
\setisabellecontext{Brake{\isacharunderscore}{\kern0pt}System}%
\isakeywordONE{lemma}\isamarkupfalse%
\ cp{\isacharunderscore}{\kern0pt}OclIsTypeOf\isactrlsub P\isactrlsub a\isactrlsub r\isactrlsub a\isactrlsub m\isactrlsub e\isactrlsub t\isactrlsub e\isactrlsub r{\isacharunderscore}{\kern0pt}Parameter{\isacharunderscore}{\kern0pt}StringParameter{\isacharcolon}{\kern0pt}\isanewline}%
\SNIP{lemma:cp-OclIsTypeOfParameter-Parameter-StringParameter-1}{%
\ \ {\isachardoublequoteopen}cp\ P\ {\isasymLongrightarrow}\ cp{\isacharparenleft}{\kern0pt}{\isasymlambda}X\ {\isachardot}{\kern0pt}{\isacharparenleft}{\kern0pt}P{\isacharparenleft}{\kern0pt}X{\isacharcolon}{\kern0pt}{\isacharcolon}{\kern0pt}Parameter{\isacharparenright}{\kern0pt}{\isacharcolon}{\kern0pt}{\isacharcolon}{\kern0pt}StringParameter{\isacharparenright}{\kern0pt}{\isachardot}{\kern0pt}oclIsTypeOf{\isacharparenleft}{\kern0pt}Parameter{\isacharparenright}{\kern0pt}{\isacharparenright}{\kern0pt}{\isachardoublequoteclose}\isadelimproof
\endisadelimproof
\isanewline}%
\SNIP{lemma:cp-OclIsTypeOfParameter-Parameter-StringParameter-2}{%
\isadelimproof
\ \ \endisadelimproof
\isatagproof
\isakeywordONE{by}\isamarkupfalse%
{\isacharparenleft}{\kern0pt}rule\ cpI{\isadigit{1}}{\isacharcomma}{\kern0pt}\ simp{\isacharunderscore}{\kern0pt}all\ add{\isacharcolon}{\kern0pt}\ OclIsTypeOf\isactrlsub P\isactrlsub a\isactrlsub r\isactrlsub a\isactrlsub m\isactrlsub e\isactrlsub t\isactrlsub e\isactrlsub r{\isacharunderscore}{\kern0pt}StringParameter{\isacharparenright}{\kern0pt}\endisatagproof
\isadelimproof
\endisadelimproof
}%
\SNIP{lemma:cp-OclIsTypeOfStringParameter-Parameter-StringParameter-0}{%
\setisabellecontext{Brake{\isacharunderscore}{\kern0pt}System}%
\isakeywordONE{lemma}\isamarkupfalse%
\ cp{\isacharunderscore}{\kern0pt}OclIsTypeOf\isactrlsub S\isactrlsub t\isactrlsub r\isactrlsub i\isactrlsub n\isactrlsub g\isactrlsub P\isactrlsub a\isactrlsub r\isactrlsub a\isactrlsub m\isactrlsub e\isactrlsub t\isactrlsub e\isactrlsub r{\isacharunderscore}{\kern0pt}Parameter{\isacharunderscore}{\kern0pt}StringParameter{\isacharcolon}{\kern0pt}\isanewline}%
\SNIP{lemma:cp-OclIsTypeOfStringParameter-Parameter-StringParameter-1}{%
\ \ {\isachardoublequoteopen}cp\ P\ {\isasymLongrightarrow}\ cp{\isacharparenleft}{\kern0pt}{\isasymlambda}X\ {\isachardot}{\kern0pt}{\isacharparenleft}{\kern0pt}P{\isacharparenleft}{\kern0pt}X{\isacharcolon}{\kern0pt}{\isacharcolon}{\kern0pt}Parameter{\isacharparenright}{\kern0pt}{\isacharcolon}{\kern0pt}{\isacharcolon}{\kern0pt}StringParameter{\isacharparenright}{\kern0pt}{\isachardot}{\kern0pt}oclIsTypeOf{\isacharparenleft}{\kern0pt}StringParameter{\isacharparenright}{\kern0pt}{\isacharparenright}{\kern0pt}{\isachardoublequoteclose}\isadelimproof
\endisadelimproof
\isanewline}%
\SNIP{lemma:cp-OclIsTypeOfStringParameter-Parameter-StringParameter-2}{%
\isadelimproof
\ \ \endisadelimproof
\isatagproof
\isakeywordONE{by}\isamarkupfalse%
{\isacharparenleft}{\kern0pt}rule\ cpI{\isadigit{1}}{\isacharcomma}{\kern0pt}\ simp{\isacharunderscore}{\kern0pt}all\ add{\isacharcolon}{\kern0pt}\ OclIsTypeOf\isactrlsub S\isactrlsub t\isactrlsub r\isactrlsub i\isactrlsub n\isactrlsub g\isactrlsub P\isactrlsub a\isactrlsub r\isactrlsub a\isactrlsub m\isactrlsub e\isactrlsub t\isactrlsub e\isactrlsub r{\isacharunderscore}{\kern0pt}StringParameter{\isacharparenright}{\kern0pt}\endisatagproof
\isadelimproof
\endisadelimproof
}%
\SNIP{lemma:cp-OclIsTypeOfParameter-BooleanParameter-BooleanParameter-0}{%
\setisabellecontext{Brake{\isacharunderscore}{\kern0pt}System}%
\isakeywordONE{lemma}\isamarkupfalse%
\ cp{\isacharunderscore}{\kern0pt}OclIsTypeOf\isactrlsub P\isactrlsub a\isactrlsub r\isactrlsub a\isactrlsub m\isactrlsub e\isactrlsub t\isactrlsub e\isactrlsub r{\isacharunderscore}{\kern0pt}BooleanParameter{\isacharunderscore}{\kern0pt}BooleanParameter{\isacharcolon}{\kern0pt}\isanewline}%
\SNIP{lemma:cp-OclIsTypeOfParameter-BooleanParameter-BooleanParameter-1}{%
\ \ {\isachardoublequoteopen}cp\ P\ {\isasymLongrightarrow}\ cp{\isacharparenleft}{\kern0pt}{\isasymlambda}X\ {\isachardot}{\kern0pt}{\isacharparenleft}{\kern0pt}P{\isacharparenleft}{\kern0pt}X{\isacharcolon}{\kern0pt}{\isacharcolon}{\kern0pt}BooleanParameter{\isacharparenright}{\kern0pt}{\isacharcolon}{\kern0pt}{\isacharcolon}{\kern0pt}BooleanParameter{\isacharparenright}{\kern0pt}{\isachardot}{\kern0pt}oclIsTypeOf{\isacharparenleft}{\kern0pt}Parameter{\isacharparenright}{\kern0pt}{\isacharparenright}{\kern0pt}{\isachardoublequoteclose}\isadelimproof
\endisadelimproof
\isanewline}%
\SNIP{lemma:cp-OclIsTypeOfParameter-BooleanParameter-BooleanParameter-2}{%
\isadelimproof
\ \ \endisadelimproof
\isatagproof
\isakeywordONE{by}\isamarkupfalse%
{\isacharparenleft}{\kern0pt}rule\ cpI{\isadigit{1}}{\isacharcomma}{\kern0pt}\ simp{\isacharunderscore}{\kern0pt}all\ add{\isacharcolon}{\kern0pt}\ OclIsTypeOf\isactrlsub P\isactrlsub a\isactrlsub r\isactrlsub a\isactrlsub m\isactrlsub e\isactrlsub t\isactrlsub e\isactrlsub r{\isacharunderscore}{\kern0pt}BooleanParameter{\isacharparenright}{\kern0pt}\endisatagproof
\isadelimproof
\endisadelimproof
}%
\SNIP{lemma:cp-OclIsTypeOfParameter-BooleanParameter-Parameter-0}{%
\setisabellecontext{Brake{\isacharunderscore}{\kern0pt}System}%
\isakeywordONE{lemma}\isamarkupfalse%
\ cp{\isacharunderscore}{\kern0pt}OclIsTypeOf\isactrlsub P\isactrlsub a\isactrlsub r\isactrlsub a\isactrlsub m\isactrlsub e\isactrlsub t\isactrlsub e\isactrlsub r{\isacharunderscore}{\kern0pt}BooleanParameter{\isacharunderscore}{\kern0pt}Parameter{\isacharcolon}{\kern0pt}\isanewline}%
\SNIP{lemma:cp-OclIsTypeOfParameter-BooleanParameter-Parameter-1}{%
\ \ {\isachardoublequoteopen}cp\ P\ {\isasymLongrightarrow}\ cp{\isacharparenleft}{\kern0pt}{\isasymlambda}X\ {\isachardot}{\kern0pt}{\isacharparenleft}{\kern0pt}P{\isacharparenleft}{\kern0pt}X{\isacharcolon}{\kern0pt}{\isacharcolon}{\kern0pt}BooleanParameter{\isacharparenright}{\kern0pt}{\isacharcolon}{\kern0pt}{\isacharcolon}{\kern0pt}Parameter{\isacharparenright}{\kern0pt}{\isachardot}{\kern0pt}oclIsTypeOf{\isacharparenleft}{\kern0pt}Parameter{\isacharparenright}{\kern0pt}{\isacharparenright}{\kern0pt}{\isachardoublequoteclose}\isadelimproof
\endisadelimproof
\isanewline}%
\SNIP{lemma:cp-OclIsTypeOfParameter-BooleanParameter-Parameter-2}{%
\isadelimproof
\ \ \endisadelimproof
\isatagproof
\isakeywordONE{by}\isamarkupfalse%
{\isacharparenleft}{\kern0pt}rule\ cpI{\isadigit{1}}{\isacharcomma}{\kern0pt}\ simp{\isacharunderscore}{\kern0pt}all\ add{\isacharcolon}{\kern0pt}\ OclIsTypeOf\isactrlsub P\isactrlsub a\isactrlsub r\isactrlsub a\isactrlsub m\isactrlsub e\isactrlsub t\isactrlsub e\isactrlsub r{\isacharunderscore}{\kern0pt}Parameter{\isacharparenright}{\kern0pt}\endisatagproof
\isadelimproof
\endisadelimproof
}%
\SNIP{lemma:cp-OclIsTypeOfParameter-Parameter-BooleanParameter-0}{%
\setisabellecontext{Brake{\isacharunderscore}{\kern0pt}System}%
\isakeywordONE{lemma}\isamarkupfalse%
\ cp{\isacharunderscore}{\kern0pt}OclIsTypeOf\isactrlsub P\isactrlsub a\isactrlsub r\isactrlsub a\isactrlsub m\isactrlsub e\isactrlsub t\isactrlsub e\isactrlsub r{\isacharunderscore}{\kern0pt}Parameter{\isacharunderscore}{\kern0pt}BooleanParameter{\isacharcolon}{\kern0pt}\isanewline}%
\SNIP{lemma:cp-OclIsTypeOfParameter-Parameter-BooleanParameter-1}{%
\ \ {\isachardoublequoteopen}cp\ P\ {\isasymLongrightarrow}\ cp{\isacharparenleft}{\kern0pt}{\isasymlambda}X\ {\isachardot}{\kern0pt}{\isacharparenleft}{\kern0pt}P{\isacharparenleft}{\kern0pt}X{\isacharcolon}{\kern0pt}{\isacharcolon}{\kern0pt}Parameter{\isacharparenright}{\kern0pt}{\isacharcolon}{\kern0pt}{\isacharcolon}{\kern0pt}BooleanParameter{\isacharparenright}{\kern0pt}{\isachardot}{\kern0pt}oclIsTypeOf{\isacharparenleft}{\kern0pt}Parameter{\isacharparenright}{\kern0pt}{\isacharparenright}{\kern0pt}{\isachardoublequoteclose}\isadelimproof
\endisadelimproof
\isanewline}%
\SNIP{lemma:cp-OclIsTypeOfParameter-Parameter-BooleanParameter-2}{%
\isadelimproof
\ \ \endisadelimproof
\isatagproof
\isakeywordONE{by}\isamarkupfalse%
{\isacharparenleft}{\kern0pt}rule\ cpI{\isadigit{1}}{\isacharcomma}{\kern0pt}\ simp{\isacharunderscore}{\kern0pt}all\ add{\isacharcolon}{\kern0pt}\ OclIsTypeOf\isactrlsub P\isactrlsub a\isactrlsub r\isactrlsub a\isactrlsub m\isactrlsub e\isactrlsub t\isactrlsub e\isactrlsub r{\isacharunderscore}{\kern0pt}BooleanParameter{\isacharparenright}{\kern0pt}\endisatagproof
\isadelimproof
\endisadelimproof
}%
\SNIP{lemma:cp-OclIsTypeOfBooleanParameter-Parameter-BooleanParameter-0}{%
\setisabellecontext{Brake{\isacharunderscore}{\kern0pt}System}%
\isakeywordONE{lemma}\isamarkupfalse%
\ cp{\isacharunderscore}{\kern0pt}OclIsTypeOf\isactrlsub B\isactrlsub o\isactrlsub o\isactrlsub l\isactrlsub e\isactrlsub a\isactrlsub n\isactrlsub P\isactrlsub a\isactrlsub r\isactrlsub a\isactrlsub m\isactrlsub e\isactrlsub t\isactrlsub e\isactrlsub r{\isacharunderscore}{\kern0pt}Parameter{\isacharunderscore}{\kern0pt}BooleanParameter{\isacharcolon}{\kern0pt}\isanewline}%
\SNIP{lemma:cp-OclIsTypeOfBooleanParameter-Parameter-BooleanParameter-1}{%
\ \ {\isachardoublequoteopen}cp\ P\ {\isasymLongrightarrow}\ cp{\isacharparenleft}{\kern0pt}{\isasymlambda}X\ {\isachardot}{\kern0pt}{\isacharparenleft}{\kern0pt}P{\isacharparenleft}{\kern0pt}X{\isacharcolon}{\kern0pt}{\isacharcolon}{\kern0pt}Parameter{\isacharparenright}{\kern0pt}{\isacharcolon}{\kern0pt}{\isacharcolon}{\kern0pt}BooleanParameter{\isacharparenright}{\kern0pt}{\isachardot}{\kern0pt}oclIsTypeOf{\isacharparenleft}{\kern0pt}BooleanParameter{\isacharparenright}{\kern0pt}{\isacharparenright}{\kern0pt}{\isachardoublequoteclose}\isadelimproof
\endisadelimproof
\isanewline}%
\SNIP{lemma:cp-OclIsTypeOfBooleanParameter-Parameter-BooleanParameter-2}{%
\isadelimproof
\ \ \endisadelimproof
\isatagproof
\isakeywordONE{by}\isamarkupfalse%
{\isacharparenleft}{\kern0pt}rule\ cpI{\isadigit{1}}{\isacharcomma}{\kern0pt}\ simp{\isacharunderscore}{\kern0pt}all\ add{\isacharcolon}{\kern0pt}\ OclIsTypeOf\isactrlsub B\isactrlsub o\isactrlsub o\isactrlsub l\isactrlsub e\isactrlsub a\isactrlsub n\isactrlsub P\isactrlsub a\isactrlsub r\isactrlsub a\isactrlsub m\isactrlsub e\isactrlsub t\isactrlsub e\isactrlsub r{\isacharunderscore}{\kern0pt}BooleanParameter{\isacharparenright}{\kern0pt}\endisatagproof
\isadelimproof
\endisadelimproof
}%
\SNIP{lemma:OclIsTypeOfBrakeSystem-BrakeSystem--0}{%
\setisabellecontext{Brake{\isacharunderscore}{\kern0pt}System}%
\isakeywordONE{lemma}\isamarkupfalse%
\ OclIsTypeOf\isactrlsub B\isactrlsub r\isactrlsub a\isactrlsub k\isactrlsub e\isactrlsub S\isactrlsub y\isactrlsub s\isactrlsub t\isactrlsub e\isactrlsub m{\isacharunderscore}{\kern0pt}BrakeSystem{\isacharprime}{\kern0pt}{\isacharcolon}{\kern0pt}\isanewline}%
\SNIP{lemma:OclIsTypeOfBrakeSystem-BrakeSystem--1}{%
\ \ \isakeywordTWO{fixes}\ X\ {\isacharcolon}{\kern0pt}{\isacharcolon}{\kern0pt}\ {\isachardoublequoteopen}BrakeSystem{\isachardoublequoteclose}\isanewline}%
\SNIP{lemma:OclIsTypeOfBrakeSystem-BrakeSystem--2}{%
\ \ \isakeywordTWO{shows}\ {\isachardoublequoteopen}X\ {\isachardot}{\kern0pt}oclIsTypeOf{\isacharparenleft}{\kern0pt}BrakeSystem{\isacharparenright}{\kern0pt}\ {\isacharequal}{\kern0pt}\ {\isacharparenleft}{\kern0pt}{\isasymlambda}\ {\isasymtau}\ {\isacharcolon}{\kern0pt}{\isacharcolon}{\kern0pt}\ {\isacharparenleft}{\kern0pt}{\isasymAA}\ st{\isacharparenright}{\kern0pt}{\isachardot}{\kern0pt}\isanewline}%
\SNIP{lemma:OclIsTypeOfBrakeSystem-BrakeSystem--3}{%
\ \ \ \ \ \ \ \ \ \ \ \ if\ {\isasymtau}\ {\isasymTurnstile}\ {\isasymupsilon}\ X\isanewline}%
\SNIP{lemma:OclIsTypeOfBrakeSystem-BrakeSystem--4}{%
\ \ \ \ \ \ \ \ \ \ \ \ then\ case\ X\ {\isasymtau}\ of\isanewline}%
\SNIP{lemma:OclIsTypeOfBrakeSystem-BrakeSystem--5}{%
\ \ \ \ \ \ \ \ \ \ \ \ \ \ \ \ \ \ \ \ {\isasymbottom}\ {\isasymRightarrow}\ invalid\ {\isasymtau}\ {\isacharbar}{\kern0pt}\isanewline}%
\SNIP{lemma:OclIsTypeOfBrakeSystem-BrakeSystem--6}{%
\ \ \ \ \ \ \ \ \ \ \ \ \ \ \ \ \ \ \ \ {\isacharunderscore}{\kern0pt}\ {\isasymRightarrow}\ true\ {\isasymtau}\isanewline}%
\SNIP{lemma:OclIsTypeOfBrakeSystem-BrakeSystem--7}{%
\ \ \ \ \ \ \ \ \ \ \ \ else\ invalid\ {\isasymtau}{\isacharparenright}{\kern0pt}{\isachardoublequoteclose}\isadelimproof
\endisadelimproof
\isanewline}%
\SNIP{lemma:OclIsTypeOfBrakeSystem-BrakeSystem--8}{%
\isadelimproof
\ \ \endisadelimproof
\isatagproof
\isakeywordONE{unfolding}\isamarkupfalse%
\ OclIsTypeOf\isactrlsub B\isactrlsub r\isactrlsub a\isactrlsub k\isactrlsub e\isactrlsub S\isactrlsub y\isactrlsub s\isactrlsub t\isactrlsub e\isactrlsub m{\isacharunderscore}{\kern0pt}BrakeSystem\ foundation{\isadigit{1}}{\isadigit{8}}{\isacharprime}{\kern0pt}\ bot{\isacharunderscore}{\kern0pt}option{\isacharunderscore}{\kern0pt}def%
\endisatagproof
\isanewline}%
\SNIP{lemma:OclIsTypeOfBrakeSystem-BrakeSystem--9}{%
\isatagproof
\ \ \isakeywordONE{by}\isamarkupfalse%
\ {\isacharparenleft}{\kern0pt}rule\ ext{\isacharcomma}{\kern0pt}\ simp{\isacharparenright}{\kern0pt}\endisatagproof
\isadelimproof
\endisadelimproof
}%
\SNIP{lemma:OclIsTypeOfBrakeComponent-BrakeComponent--0}{%
\setisabellecontext{Brake{\isacharunderscore}{\kern0pt}System}%
\isakeywordONE{lemma}\isamarkupfalse%
\ OclIsTypeOf\isactrlsub B\isactrlsub r\isactrlsub a\isactrlsub k\isactrlsub e\isactrlsub C\isactrlsub o\isactrlsub m\isactrlsub p\isactrlsub o\isactrlsub n\isactrlsub e\isactrlsub n\isactrlsub t{\isacharunderscore}{\kern0pt}BrakeComponent{\isacharprime}{\kern0pt}{\isacharcolon}{\kern0pt}\isanewline}%
\SNIP{lemma:OclIsTypeOfBrakeComponent-BrakeComponent--1}{%
\ \ \isakeywordTWO{fixes}\ X\ {\isacharcolon}{\kern0pt}{\isacharcolon}{\kern0pt}\ {\isachardoublequoteopen}BrakeComponent{\isachardoublequoteclose}\isanewline}%
\SNIP{lemma:OclIsTypeOfBrakeComponent-BrakeComponent--2}{%
\ \ \isakeywordTWO{shows}\ {\isachardoublequoteopen}X\ {\isachardot}{\kern0pt}oclIsTypeOf{\isacharparenleft}{\kern0pt}BrakeComponent{\isacharparenright}{\kern0pt}\ {\isacharequal}{\kern0pt}\ {\isacharparenleft}{\kern0pt}{\isasymlambda}\ {\isasymtau}\ {\isacharcolon}{\kern0pt}{\isacharcolon}{\kern0pt}\ {\isacharparenleft}{\kern0pt}{\isasymAA}\ st{\isacharparenright}{\kern0pt}{\isachardot}{\kern0pt}\isanewline}%
\SNIP{lemma:OclIsTypeOfBrakeComponent-BrakeComponent--3}{%
\ \ \ \ \ \ \ \ \ \ \ \ if\ {\isasymtau}\ {\isasymTurnstile}\ {\isasymupsilon}\ X\isanewline}%
\SNIP{lemma:OclIsTypeOfBrakeComponent-BrakeComponent--4}{%
\ \ \ \ \ \ \ \ \ \ \ \ then\ case\ X\ {\isasymtau}\ of\isanewline}%
\SNIP{lemma:OclIsTypeOfBrakeComponent-BrakeComponent--5}{%
\ \ \ \ \ \ \ \ \ \ \ \ \ \ \ \ \ \ \ \ {\isasymbottom}\ {\isasymRightarrow}\ invalid\ {\isasymtau}\ {\isacharbar}{\kern0pt}\isanewline}%
\SNIP{lemma:OclIsTypeOfBrakeComponent-BrakeComponent--6}{%
\ \ \ \ \ \ \ \ \ \ \ \ \ \ \ \ \ \ \ \ {\isacharunderscore}{\kern0pt}\ {\isasymRightarrow}\ true\ {\isasymtau}\isanewline}%
\SNIP{lemma:OclIsTypeOfBrakeComponent-BrakeComponent--7}{%
\ \ \ \ \ \ \ \ \ \ \ \ else\ invalid\ {\isasymtau}{\isacharparenright}{\kern0pt}{\isachardoublequoteclose}\isadelimproof
\endisadelimproof
\isanewline}%
\SNIP{lemma:OclIsTypeOfBrakeComponent-BrakeComponent--8}{%
\isadelimproof
\ \ \endisadelimproof
\isatagproof
\isakeywordONE{unfolding}\isamarkupfalse%
\ OclIsTypeOf\isactrlsub B\isactrlsub r\isactrlsub a\isactrlsub k\isactrlsub e\isactrlsub C\isactrlsub o\isactrlsub m\isactrlsub p\isactrlsub o\isactrlsub n\isactrlsub e\isactrlsub n\isactrlsub t{\isacharunderscore}{\kern0pt}BrakeComponent\ foundation{\isadigit{1}}{\isadigit{8}}{\isacharprime}{\kern0pt}\ bot{\isacharunderscore}{\kern0pt}option{\isacharunderscore}{\kern0pt}def%
\endisatagproof
\isanewline}%
\SNIP{lemma:OclIsTypeOfBrakeComponent-BrakeComponent--9}{%
\isatagproof
\ \ \isakeywordONE{by}\isamarkupfalse%
\ {\isacharparenleft}{\kern0pt}rule\ ext{\isacharcomma}{\kern0pt}\ simp{\isacharparenright}{\kern0pt}\endisatagproof
\isadelimproof
\endisadelimproof
}%
\SNIP{lemma:OclIsTypeOfABSSensor-ABSSensor--0}{%
\setisabellecontext{Brake{\isacharunderscore}{\kern0pt}System}%
\isakeywordONE{lemma}\isamarkupfalse%
\ OclIsTypeOf\isactrlsub A\isactrlsub B\isactrlsub S\isactrlsub S\isactrlsub e\isactrlsub n\isactrlsub s\isactrlsub o\isactrlsub r{\isacharunderscore}{\kern0pt}ABSSensor{\isacharprime}{\kern0pt}{\isacharcolon}{\kern0pt}\isanewline}%
\SNIP{lemma:OclIsTypeOfABSSensor-ABSSensor--1}{%
\ \ \isakeywordTWO{fixes}\ X\ {\isacharcolon}{\kern0pt}{\isacharcolon}{\kern0pt}\ {\isachardoublequoteopen}ABSSensor{\isachardoublequoteclose}\isanewline}%
\SNIP{lemma:OclIsTypeOfABSSensor-ABSSensor--2}{%
\ \ \isakeywordTWO{shows}\ {\isachardoublequoteopen}X\ {\isachardot}{\kern0pt}oclIsTypeOf{\isacharparenleft}{\kern0pt}ABSSensor{\isacharparenright}{\kern0pt}\ {\isacharequal}{\kern0pt}\ {\isacharparenleft}{\kern0pt}{\isasymlambda}\ {\isasymtau}\ {\isacharcolon}{\kern0pt}{\isacharcolon}{\kern0pt}\ {\isacharparenleft}{\kern0pt}{\isasymAA}\ st{\isacharparenright}{\kern0pt}{\isachardot}{\kern0pt}\isanewline}%
\SNIP{lemma:OclIsTypeOfABSSensor-ABSSensor--3}{%
\ \ \ \ \ \ \ \ \ \ \ \ if\ {\isasymtau}\ {\isasymTurnstile}\ {\isasymupsilon}\ X\isanewline}%
\SNIP{lemma:OclIsTypeOfABSSensor-ABSSensor--4}{%
\ \ \ \ \ \ \ \ \ \ \ \ then\ case\ X\ {\isasymtau}\ of\isanewline}%
\SNIP{lemma:OclIsTypeOfABSSensor-ABSSensor--5}{%
\ \ \ \ \ \ \ \ \ \ \ \ \ \ \ \ \ \ \ \ {\isasymbottom}\ {\isasymRightarrow}\ invalid\ {\isasymtau}\ {\isacharbar}{\kern0pt}\isanewline}%
\SNIP{lemma:OclIsTypeOfABSSensor-ABSSensor--6}{%
\ \ \ \ \ \ \ \ \ \ \ \ \ \ \ \ \ \ \ \ {\isacharunderscore}{\kern0pt}\ {\isasymRightarrow}\ true\ {\isasymtau}\isanewline}%
\SNIP{lemma:OclIsTypeOfABSSensor-ABSSensor--7}{%
\ \ \ \ \ \ \ \ \ \ \ \ else\ invalid\ {\isasymtau}{\isacharparenright}{\kern0pt}{\isachardoublequoteclose}\isadelimproof
\endisadelimproof
\isanewline}%
\SNIP{lemma:OclIsTypeOfABSSensor-ABSSensor--8}{%
\isadelimproof
\ \ \endisadelimproof
\isatagproof
\isakeywordONE{unfolding}\isamarkupfalse%
\ OclIsTypeOf\isactrlsub A\isactrlsub B\isactrlsub S\isactrlsub S\isactrlsub e\isactrlsub n\isactrlsub s\isactrlsub o\isactrlsub r{\isacharunderscore}{\kern0pt}ABSSensor\ foundation{\isadigit{1}}{\isadigit{8}}{\isacharprime}{\kern0pt}\ bot{\isacharunderscore}{\kern0pt}option{\isacharunderscore}{\kern0pt}def%
\endisatagproof
\isanewline}%
\SNIP{lemma:OclIsTypeOfABSSensor-ABSSensor--9}{%
\isatagproof
\ \ \isakeywordONE{by}\isamarkupfalse%
\ {\isacharparenleft}{\kern0pt}rule\ ext{\isacharcomma}{\kern0pt}\ simp{\isacharparenright}{\kern0pt}\endisatagproof
\isadelimproof
\endisadelimproof
}%
\SNIP{lemma:OclIsTypeOfBrakeCaliper-BrakeCaliper--0}{%
\setisabellecontext{Brake{\isacharunderscore}{\kern0pt}System}%
\isakeywordONE{lemma}\isamarkupfalse%
\ OclIsTypeOf\isactrlsub B\isactrlsub r\isactrlsub a\isactrlsub k\isactrlsub e\isactrlsub C\isactrlsub a\isactrlsub l\isactrlsub i\isactrlsub p\isactrlsub e\isactrlsub r{\isacharunderscore}{\kern0pt}BrakeCaliper{\isacharprime}{\kern0pt}{\isacharcolon}{\kern0pt}\isanewline}%
\SNIP{lemma:OclIsTypeOfBrakeCaliper-BrakeCaliper--1}{%
\ \ \isakeywordTWO{fixes}\ X\ {\isacharcolon}{\kern0pt}{\isacharcolon}{\kern0pt}\ {\isachardoublequoteopen}BrakeCaliper{\isachardoublequoteclose}\isanewline}%
\SNIP{lemma:OclIsTypeOfBrakeCaliper-BrakeCaliper--2}{%
\ \ \isakeywordTWO{shows}\ {\isachardoublequoteopen}X\ {\isachardot}{\kern0pt}oclIsTypeOf{\isacharparenleft}{\kern0pt}BrakeCaliper{\isacharparenright}{\kern0pt}\ {\isacharequal}{\kern0pt}\ {\isacharparenleft}{\kern0pt}{\isasymlambda}\ {\isasymtau}\ {\isacharcolon}{\kern0pt}{\isacharcolon}{\kern0pt}\ {\isacharparenleft}{\kern0pt}{\isasymAA}\ st{\isacharparenright}{\kern0pt}{\isachardot}{\kern0pt}\isanewline}%
\SNIP{lemma:OclIsTypeOfBrakeCaliper-BrakeCaliper--3}{%
\ \ \ \ \ \ \ \ \ \ \ \ if\ {\isasymtau}\ {\isasymTurnstile}\ {\isasymupsilon}\ X\isanewline}%
\SNIP{lemma:OclIsTypeOfBrakeCaliper-BrakeCaliper--4}{%
\ \ \ \ \ \ \ \ \ \ \ \ then\ case\ X\ {\isasymtau}\ of\isanewline}%
\SNIP{lemma:OclIsTypeOfBrakeCaliper-BrakeCaliper--5}{%
\ \ \ \ \ \ \ \ \ \ \ \ \ \ \ \ \ \ \ \ {\isasymbottom}\ {\isasymRightarrow}\ invalid\ {\isasymtau}\ {\isacharbar}{\kern0pt}\isanewline}%
\SNIP{lemma:OclIsTypeOfBrakeCaliper-BrakeCaliper--6}{%
\ \ \ \ \ \ \ \ \ \ \ \ \ \ \ \ \ \ \ \ {\isacharunderscore}{\kern0pt}\ {\isasymRightarrow}\ true\ {\isasymtau}\isanewline}%
\SNIP{lemma:OclIsTypeOfBrakeCaliper-BrakeCaliper--7}{%
\ \ \ \ \ \ \ \ \ \ \ \ else\ invalid\ {\isasymtau}{\isacharparenright}{\kern0pt}{\isachardoublequoteclose}\isadelimproof
\endisadelimproof
\isanewline}%
\SNIP{lemma:OclIsTypeOfBrakeCaliper-BrakeCaliper--8}{%
\isadelimproof
\ \ \endisadelimproof
\isatagproof
\isakeywordONE{unfolding}\isamarkupfalse%
\ OclIsTypeOf\isactrlsub B\isactrlsub r\isactrlsub a\isactrlsub k\isactrlsub e\isactrlsub C\isactrlsub a\isactrlsub l\isactrlsub i\isactrlsub p\isactrlsub e\isactrlsub r{\isacharunderscore}{\kern0pt}BrakeCaliper\ foundation{\isadigit{1}}{\isadigit{8}}{\isacharprime}{\kern0pt}\ bot{\isacharunderscore}{\kern0pt}option{\isacharunderscore}{\kern0pt}def%
\endisatagproof
\isanewline}%
\SNIP{lemma:OclIsTypeOfBrakeCaliper-BrakeCaliper--9}{%
\isatagproof
\ \ \isakeywordONE{by}\isamarkupfalse%
\ {\isacharparenleft}{\kern0pt}rule\ ext{\isacharcomma}{\kern0pt}\ simp{\isacharparenright}{\kern0pt}\endisatagproof
\isadelimproof
\endisadelimproof
}%
\SNIP{lemma:OclIsTypeOfBrakeHose-BrakeHose--0}{%
\setisabellecontext{Brake{\isacharunderscore}{\kern0pt}System}%
\isakeywordONE{lemma}\isamarkupfalse%
\ OclIsTypeOf\isactrlsub B\isactrlsub r\isactrlsub a\isactrlsub k\isactrlsub e\isactrlsub H\isactrlsub o\isactrlsub s\isactrlsub e{\isacharunderscore}{\kern0pt}BrakeHose{\isacharprime}{\kern0pt}{\isacharcolon}{\kern0pt}\isanewline}%
\SNIP{lemma:OclIsTypeOfBrakeHose-BrakeHose--1}{%
\ \ \isakeywordTWO{fixes}\ X\ {\isacharcolon}{\kern0pt}{\isacharcolon}{\kern0pt}\ {\isachardoublequoteopen}BrakeHose{\isachardoublequoteclose}\isanewline}%
\SNIP{lemma:OclIsTypeOfBrakeHose-BrakeHose--2}{%
\ \ \isakeywordTWO{shows}\ {\isachardoublequoteopen}X\ {\isachardot}{\kern0pt}oclIsTypeOf{\isacharparenleft}{\kern0pt}BrakeHose{\isacharparenright}{\kern0pt}\ {\isacharequal}{\kern0pt}\ {\isacharparenleft}{\kern0pt}{\isasymlambda}\ {\isasymtau}\ {\isacharcolon}{\kern0pt}{\isacharcolon}{\kern0pt}\ {\isacharparenleft}{\kern0pt}{\isasymAA}\ st{\isacharparenright}{\kern0pt}{\isachardot}{\kern0pt}\isanewline}%
\SNIP{lemma:OclIsTypeOfBrakeHose-BrakeHose--3}{%
\ \ \ \ \ \ \ \ \ \ \ \ if\ {\isasymtau}\ {\isasymTurnstile}\ {\isasymupsilon}\ X\isanewline}%
\SNIP{lemma:OclIsTypeOfBrakeHose-BrakeHose--4}{%
\ \ \ \ \ \ \ \ \ \ \ \ then\ case\ X\ {\isasymtau}\ of\isanewline}%
\SNIP{lemma:OclIsTypeOfBrakeHose-BrakeHose--5}{%
\ \ \ \ \ \ \ \ \ \ \ \ \ \ \ \ \ \ \ \ {\isasymbottom}\ {\isasymRightarrow}\ invalid\ {\isasymtau}\ {\isacharbar}{\kern0pt}\isanewline}%
\SNIP{lemma:OclIsTypeOfBrakeHose-BrakeHose--6}{%
\ \ \ \ \ \ \ \ \ \ \ \ \ \ \ \ \ \ \ \ {\isacharunderscore}{\kern0pt}\ {\isasymRightarrow}\ true\ {\isasymtau}\isanewline}%
\SNIP{lemma:OclIsTypeOfBrakeHose-BrakeHose--7}{%
\ \ \ \ \ \ \ \ \ \ \ \ else\ invalid\ {\isasymtau}{\isacharparenright}{\kern0pt}{\isachardoublequoteclose}\isadelimproof
\endisadelimproof
\isanewline}%
\SNIP{lemma:OclIsTypeOfBrakeHose-BrakeHose--8}{%
\isadelimproof
\ \ \endisadelimproof
\isatagproof
\isakeywordONE{unfolding}\isamarkupfalse%
\ OclIsTypeOf\isactrlsub B\isactrlsub r\isactrlsub a\isactrlsub k\isactrlsub e\isactrlsub H\isactrlsub o\isactrlsub s\isactrlsub e{\isacharunderscore}{\kern0pt}BrakeHose\ foundation{\isadigit{1}}{\isadigit{8}}{\isacharprime}{\kern0pt}\ bot{\isacharunderscore}{\kern0pt}option{\isacharunderscore}{\kern0pt}def%
\endisatagproof
\isanewline}%
\SNIP{lemma:OclIsTypeOfBrakeHose-BrakeHose--9}{%
\isatagproof
\ \ \isakeywordONE{by}\isamarkupfalse%
\ {\isacharparenleft}{\kern0pt}rule\ ext{\isacharcomma}{\kern0pt}\ simp{\isacharparenright}{\kern0pt}\endisatagproof
\isadelimproof
\endisadelimproof
}%
\SNIP{lemma:OclIsTypeOfBrakeDisk-BrakeDisk--0}{%
\setisabellecontext{Brake{\isacharunderscore}{\kern0pt}System}%
\isakeywordONE{lemma}\isamarkupfalse%
\ OclIsTypeOf\isactrlsub B\isactrlsub r\isactrlsub a\isactrlsub k\isactrlsub e\isactrlsub D\isactrlsub i\isactrlsub s\isactrlsub k{\isacharunderscore}{\kern0pt}BrakeDisk{\isacharprime}{\kern0pt}{\isacharcolon}{\kern0pt}\isanewline}%
\SNIP{lemma:OclIsTypeOfBrakeDisk-BrakeDisk--1}{%
\ \ \isakeywordTWO{fixes}\ X\ {\isacharcolon}{\kern0pt}{\isacharcolon}{\kern0pt}\ {\isachardoublequoteopen}BrakeDisk{\isachardoublequoteclose}\isanewline}%
\SNIP{lemma:OclIsTypeOfBrakeDisk-BrakeDisk--2}{%
\ \ \isakeywordTWO{shows}\ {\isachardoublequoteopen}X\ {\isachardot}{\kern0pt}oclIsTypeOf{\isacharparenleft}{\kern0pt}BrakeDisk{\isacharparenright}{\kern0pt}\ {\isacharequal}{\kern0pt}\ {\isacharparenleft}{\kern0pt}{\isasymlambda}\ {\isasymtau}\ {\isacharcolon}{\kern0pt}{\isacharcolon}{\kern0pt}\ {\isacharparenleft}{\kern0pt}{\isasymAA}\ st{\isacharparenright}{\kern0pt}{\isachardot}{\kern0pt}\isanewline}%
\SNIP{lemma:OclIsTypeOfBrakeDisk-BrakeDisk--3}{%
\ \ \ \ \ \ \ \ \ \ \ \ if\ {\isasymtau}\ {\isasymTurnstile}\ {\isasymupsilon}\ X\isanewline}%
\SNIP{lemma:OclIsTypeOfBrakeDisk-BrakeDisk--4}{%
\ \ \ \ \ \ \ \ \ \ \ \ then\ case\ X\ {\isasymtau}\ of\isanewline}%
\SNIP{lemma:OclIsTypeOfBrakeDisk-BrakeDisk--5}{%
\ \ \ \ \ \ \ \ \ \ \ \ \ \ \ \ \ \ \ \ {\isasymbottom}\ {\isasymRightarrow}\ invalid\ {\isasymtau}\ {\isacharbar}{\kern0pt}\isanewline}%
\SNIP{lemma:OclIsTypeOfBrakeDisk-BrakeDisk--6}{%
\ \ \ \ \ \ \ \ \ \ \ \ \ \ \ \ \ \ \ \ {\isacharunderscore}{\kern0pt}\ {\isasymRightarrow}\ true\ {\isasymtau}\isanewline}%
\SNIP{lemma:OclIsTypeOfBrakeDisk-BrakeDisk--7}{%
\ \ \ \ \ \ \ \ \ \ \ \ else\ invalid\ {\isasymtau}{\isacharparenright}{\kern0pt}{\isachardoublequoteclose}\isadelimproof
\endisadelimproof
\isanewline}%
\SNIP{lemma:OclIsTypeOfBrakeDisk-BrakeDisk--8}{%
\isadelimproof
\ \ \endisadelimproof
\isatagproof
\isakeywordONE{unfolding}\isamarkupfalse%
\ OclIsTypeOf\isactrlsub B\isactrlsub r\isactrlsub a\isactrlsub k\isactrlsub e\isactrlsub D\isactrlsub i\isactrlsub s\isactrlsub k{\isacharunderscore}{\kern0pt}BrakeDisk\ foundation{\isadigit{1}}{\isadigit{8}}{\isacharprime}{\kern0pt}\ bot{\isacharunderscore}{\kern0pt}option{\isacharunderscore}{\kern0pt}def%
\endisatagproof
\isanewline}%
\SNIP{lemma:OclIsTypeOfBrakeDisk-BrakeDisk--9}{%
\isatagproof
\ \ \isakeywordONE{by}\isamarkupfalse%
\ {\isacharparenleft}{\kern0pt}rule\ ext{\isacharcomma}{\kern0pt}\ simp{\isacharparenright}{\kern0pt}\endisatagproof
\isadelimproof
\endisadelimproof
}%
\SNIP{lemma:OclIsTypeOfBrakePad-BrakePad--0}{%
\setisabellecontext{Brake{\isacharunderscore}{\kern0pt}System}%
\isakeywordONE{lemma}\isamarkupfalse%
\ OclIsTypeOf\isactrlsub B\isactrlsub r\isactrlsub a\isactrlsub k\isactrlsub e\isactrlsub P\isactrlsub a\isactrlsub d{\isacharunderscore}{\kern0pt}BrakePad{\isacharprime}{\kern0pt}{\isacharcolon}{\kern0pt}\isanewline}%
\SNIP{lemma:OclIsTypeOfBrakePad-BrakePad--1}{%
\ \ \isakeywordTWO{fixes}\ X\ {\isacharcolon}{\kern0pt}{\isacharcolon}{\kern0pt}\ {\isachardoublequoteopen}BrakePad{\isachardoublequoteclose}\isanewline}%
\SNIP{lemma:OclIsTypeOfBrakePad-BrakePad--2}{%
\ \ \isakeywordTWO{shows}\ {\isachardoublequoteopen}X\ {\isachardot}{\kern0pt}oclIsTypeOf{\isacharparenleft}{\kern0pt}BrakePad{\isacharparenright}{\kern0pt}\ {\isacharequal}{\kern0pt}\ {\isacharparenleft}{\kern0pt}{\isasymlambda}\ {\isasymtau}\ {\isacharcolon}{\kern0pt}{\isacharcolon}{\kern0pt}\ {\isacharparenleft}{\kern0pt}{\isasymAA}\ st{\isacharparenright}{\kern0pt}{\isachardot}{\kern0pt}\isanewline}%
\SNIP{lemma:OclIsTypeOfBrakePad-BrakePad--3}{%
\ \ \ \ \ \ \ \ \ \ \ \ if\ {\isasymtau}\ {\isasymTurnstile}\ {\isasymupsilon}\ X\isanewline}%
\SNIP{lemma:OclIsTypeOfBrakePad-BrakePad--4}{%
\ \ \ \ \ \ \ \ \ \ \ \ then\ case\ X\ {\isasymtau}\ of\isanewline}%
\SNIP{lemma:OclIsTypeOfBrakePad-BrakePad--5}{%
\ \ \ \ \ \ \ \ \ \ \ \ \ \ \ \ \ \ \ \ {\isasymbottom}\ {\isasymRightarrow}\ invalid\ {\isasymtau}\ {\isacharbar}{\kern0pt}\isanewline}%
\SNIP{lemma:OclIsTypeOfBrakePad-BrakePad--6}{%
\ \ \ \ \ \ \ \ \ \ \ \ \ \ \ \ \ \ \ \ {\isacharunderscore}{\kern0pt}\ {\isasymRightarrow}\ true\ {\isasymtau}\isanewline}%
\SNIP{lemma:OclIsTypeOfBrakePad-BrakePad--7}{%
\ \ \ \ \ \ \ \ \ \ \ \ else\ invalid\ {\isasymtau}{\isacharparenright}{\kern0pt}{\isachardoublequoteclose}\isadelimproof
\endisadelimproof
\isanewline}%
\SNIP{lemma:OclIsTypeOfBrakePad-BrakePad--8}{%
\isadelimproof
\ \ \endisadelimproof
\isatagproof
\isakeywordONE{unfolding}\isamarkupfalse%
\ OclIsTypeOf\isactrlsub B\isactrlsub r\isactrlsub a\isactrlsub k\isactrlsub e\isactrlsub P\isactrlsub a\isactrlsub d{\isacharunderscore}{\kern0pt}BrakePad\ foundation{\isadigit{1}}{\isadigit{8}}{\isacharprime}{\kern0pt}\ bot{\isacharunderscore}{\kern0pt}option{\isacharunderscore}{\kern0pt}def%
\endisatagproof
\isanewline}%
\SNIP{lemma:OclIsTypeOfBrakePad-BrakePad--9}{%
\isatagproof
\ \ \isakeywordONE{by}\isamarkupfalse%
\ {\isacharparenleft}{\kern0pt}rule\ ext{\isacharcomma}{\kern0pt}\ simp{\isacharparenright}{\kern0pt}\endisatagproof
\isadelimproof
\endisadelimproof
}%
\SNIP{lemma:OclIsTypeOfCAD-Model-CAD-Model--0}{%
\setisabellecontext{Brake{\isacharunderscore}{\kern0pt}System}%
\isakeywordONE{lemma}\isamarkupfalse%
\ OclIsTypeOf\isactrlsub C\isactrlsub A\isactrlsub D\isactrlsub {\isacharunderscore}{\kern0pt}\isactrlsub M\isactrlsub o\isactrlsub d\isactrlsub e\isactrlsub l{\isacharunderscore}{\kern0pt}CAD{\isacharunderscore}{\kern0pt}Model{\isacharprime}{\kern0pt}{\isacharcolon}{\kern0pt}\isanewline}%
\SNIP{lemma:OclIsTypeOfCAD-Model-CAD-Model--1}{%
\ \ \isakeywordTWO{fixes}\ X\ {\isacharcolon}{\kern0pt}{\isacharcolon}{\kern0pt}\ {\isachardoublequoteopen}CAD{\isacharunderscore}{\kern0pt}Model{\isachardoublequoteclose}\isanewline}%
\SNIP{lemma:OclIsTypeOfCAD-Model-CAD-Model--2}{%
\ \ \isakeywordTWO{shows}\ {\isachardoublequoteopen}X\ {\isachardot}{\kern0pt}oclIsTypeOf{\isacharparenleft}{\kern0pt}CAD{\isacharunderscore}{\kern0pt}Model{\isacharparenright}{\kern0pt}\ {\isacharequal}{\kern0pt}\ {\isacharparenleft}{\kern0pt}{\isasymlambda}\ {\isasymtau}\ {\isacharcolon}{\kern0pt}{\isacharcolon}{\kern0pt}\ {\isacharparenleft}{\kern0pt}{\isasymAA}\ st{\isacharparenright}{\kern0pt}{\isachardot}{\kern0pt}\isanewline}%
\SNIP{lemma:OclIsTypeOfCAD-Model-CAD-Model--3}{%
\ \ \ \ \ \ \ \ \ \ \ \ if\ {\isasymtau}\ {\isasymTurnstile}\ {\isasymupsilon}\ X\isanewline}%
\SNIP{lemma:OclIsTypeOfCAD-Model-CAD-Model--4}{%
\ \ \ \ \ \ \ \ \ \ \ \ then\ case\ X\ {\isasymtau}\ of\isanewline}%
\SNIP{lemma:OclIsTypeOfCAD-Model-CAD-Model--5}{%
\ \ \ \ \ \ \ \ \ \ \ \ \ \ \ \ \ \ \ \ {\isasymbottom}\ {\isasymRightarrow}\ invalid\ {\isasymtau}\ {\isacharbar}{\kern0pt}\isanewline}%
\SNIP{lemma:OclIsTypeOfCAD-Model-CAD-Model--6}{%
\ \ \ \ \ \ \ \ \ \ \ \ \ \ \ \ \ \ \ \ {\isacharunderscore}{\kern0pt}\ {\isasymRightarrow}\ true\ {\isasymtau}\isanewline}%
\SNIP{lemma:OclIsTypeOfCAD-Model-CAD-Model--7}{%
\ \ \ \ \ \ \ \ \ \ \ \ else\ invalid\ {\isasymtau}{\isacharparenright}{\kern0pt}{\isachardoublequoteclose}\isadelimproof
\endisadelimproof
\isanewline}%
\SNIP{lemma:OclIsTypeOfCAD-Model-CAD-Model--8}{%
\isadelimproof
\ \ \endisadelimproof
\isatagproof
\isakeywordONE{unfolding}\isamarkupfalse%
\ OclIsTypeOf\isactrlsub C\isactrlsub A\isactrlsub D\isactrlsub {\isacharunderscore}{\kern0pt}\isactrlsub M\isactrlsub o\isactrlsub d\isactrlsub e\isactrlsub l{\isacharunderscore}{\kern0pt}CAD{\isacharunderscore}{\kern0pt}Model\ foundation{\isadigit{1}}{\isadigit{8}}{\isacharprime}{\kern0pt}\ bot{\isacharunderscore}{\kern0pt}option{\isacharunderscore}{\kern0pt}def%
\endisatagproof
\isanewline}%
\SNIP{lemma:OclIsTypeOfCAD-Model-CAD-Model--9}{%
\isatagproof
\ \ \isakeywordONE{by}\isamarkupfalse%
\ {\isacharparenleft}{\kern0pt}rule\ ext{\isacharcomma}{\kern0pt}\ simp{\isacharparenright}{\kern0pt}\endisatagproof
\isadelimproof
\endisadelimproof
}%
\SNIP{lemma:OclIsTypeOfNamespace-Namespace--0}{%
\setisabellecontext{Brake{\isacharunderscore}{\kern0pt}System}%
\isakeywordONE{lemma}\isamarkupfalse%
\ OclIsTypeOf\isactrlsub N\isactrlsub a\isactrlsub m\isactrlsub e\isactrlsub s\isactrlsub p\isactrlsub a\isactrlsub c\isactrlsub e{\isacharunderscore}{\kern0pt}Namespace{\isacharprime}{\kern0pt}{\isacharcolon}{\kern0pt}\isanewline}%
\SNIP{lemma:OclIsTypeOfNamespace-Namespace--1}{%
\ \ \isakeywordTWO{fixes}\ X\ {\isacharcolon}{\kern0pt}{\isacharcolon}{\kern0pt}\ {\isachardoublequoteopen}Namespace{\isachardoublequoteclose}\isanewline}%
\SNIP{lemma:OclIsTypeOfNamespace-Namespace--2}{%
\ \ \isakeywordTWO{shows}\ {\isachardoublequoteopen}X\ {\isachardot}{\kern0pt}oclIsTypeOf{\isacharparenleft}{\kern0pt}Namespace{\isacharparenright}{\kern0pt}\ {\isacharequal}{\kern0pt}\ {\isacharparenleft}{\kern0pt}{\isasymlambda}\ {\isasymtau}\ {\isacharcolon}{\kern0pt}{\isacharcolon}{\kern0pt}\ {\isacharparenleft}{\kern0pt}{\isasymAA}\ st{\isacharparenright}{\kern0pt}{\isachardot}{\kern0pt}\isanewline}%
\SNIP{lemma:OclIsTypeOfNamespace-Namespace--3}{%
\ \ \ \ \ \ \ \ \ \ \ \ if\ {\isasymtau}\ {\isasymTurnstile}\ {\isasymupsilon}\ X\isanewline}%
\SNIP{lemma:OclIsTypeOfNamespace-Namespace--4}{%
\ \ \ \ \ \ \ \ \ \ \ \ then\ case\ X\ {\isasymtau}\ of\isanewline}%
\SNIP{lemma:OclIsTypeOfNamespace-Namespace--5}{%
\ \ \ \ \ \ \ \ \ \ \ \ \ \ \ \ \ \ \ \ {\isasymbottom}\ {\isasymRightarrow}\ invalid\ {\isasymtau}\ {\isacharbar}{\kern0pt}\isanewline}%
\SNIP{lemma:OclIsTypeOfNamespace-Namespace--6}{%
\ \ \ \ \ \ \ \ \ \ \ \ \ \ \ \ \ \ \ \ {\isacharunderscore}{\kern0pt}\ {\isasymRightarrow}\ true\ {\isasymtau}\isanewline}%
\SNIP{lemma:OclIsTypeOfNamespace-Namespace--7}{%
\ \ \ \ \ \ \ \ \ \ \ \ else\ invalid\ {\isasymtau}{\isacharparenright}{\kern0pt}{\isachardoublequoteclose}\isadelimproof
\endisadelimproof
\isanewline}%
\SNIP{lemma:OclIsTypeOfNamespace-Namespace--8}{%
\isadelimproof
\ \ \endisadelimproof
\isatagproof
\isakeywordONE{unfolding}\isamarkupfalse%
\ OclIsTypeOf\isactrlsub N\isactrlsub a\isactrlsub m\isactrlsub e\isactrlsub s\isactrlsub p\isactrlsub a\isactrlsub c\isactrlsub e{\isacharunderscore}{\kern0pt}Namespace\ foundation{\isadigit{1}}{\isadigit{8}}{\isacharprime}{\kern0pt}\ bot{\isacharunderscore}{\kern0pt}option{\isacharunderscore}{\kern0pt}def%
\endisatagproof
\isanewline}%
\SNIP{lemma:OclIsTypeOfNamespace-Namespace--9}{%
\isatagproof
\ \ \isakeywordONE{by}\isamarkupfalse%
\ {\isacharparenleft}{\kern0pt}rule\ ext{\isacharcomma}{\kern0pt}\ simp{\isacharparenright}{\kern0pt}\endisatagproof
\isadelimproof
\endisadelimproof
}%
\SNIP{lemma:OclIsTypeOfParameter-Parameter--0}{%
\setisabellecontext{Brake{\isacharunderscore}{\kern0pt}System}%
\isakeywordONE{lemma}\isamarkupfalse%
\ OclIsTypeOf\isactrlsub P\isactrlsub a\isactrlsub r\isactrlsub a\isactrlsub m\isactrlsub e\isactrlsub t\isactrlsub e\isactrlsub r{\isacharunderscore}{\kern0pt}Parameter{\isacharprime}{\kern0pt}{\isacharcolon}{\kern0pt}\isanewline}%
\SNIP{lemma:OclIsTypeOfParameter-Parameter--1}{%
\ \ \isakeywordTWO{fixes}\ X\ {\isacharcolon}{\kern0pt}{\isacharcolon}{\kern0pt}\ {\isachardoublequoteopen}Parameter{\isachardoublequoteclose}\isanewline}%
\SNIP{lemma:OclIsTypeOfParameter-Parameter--2}{%
\ \ \isakeywordTWO{shows}\ {\isachardoublequoteopen}X\ {\isachardot}{\kern0pt}oclIsTypeOf{\isacharparenleft}{\kern0pt}Parameter{\isacharparenright}{\kern0pt}\ {\isacharequal}{\kern0pt}\ {\isacharparenleft}{\kern0pt}{\isasymlambda}\ {\isasymtau}\ {\isacharcolon}{\kern0pt}{\isacharcolon}{\kern0pt}\ {\isacharparenleft}{\kern0pt}{\isasymAA}\ st{\isacharparenright}{\kern0pt}{\isachardot}{\kern0pt}\isanewline}%
\SNIP{lemma:OclIsTypeOfParameter-Parameter--3}{%
\ \ \ \ \ \ \ \ \ \ \ \ if\ {\isasymtau}\ {\isasymTurnstile}\ {\isasymupsilon}\ X\isanewline}%
\SNIP{lemma:OclIsTypeOfParameter-Parameter--4}{%
\ \ \ \ \ \ \ \ \ \ \ \ then\ case\ X\ {\isasymtau}\ of\isanewline}%
\SNIP{lemma:OclIsTypeOfParameter-Parameter--5}{%
\ \ \ \ \ \ \ \ \ \ \ \ \ \ \ \ \ \ \ \ {\isasymbottom}\ {\isasymRightarrow}\ invalid\ {\isasymtau}\ {\isacharbar}{\kern0pt}\isanewline}%
\SNIP{lemma:OclIsTypeOfParameter-Parameter--6}{%
\ \ \ \ \ \ \ \ \ \ \ \ \ \ \ \ \ \ \ \ {\isacharunderscore}{\kern0pt}\ {\isasymRightarrow}\ true\ {\isasymtau}\isanewline}%
\SNIP{lemma:OclIsTypeOfParameter-Parameter--7}{%
\ \ \ \ \ \ \ \ \ \ \ \ else\ invalid\ {\isasymtau}{\isacharparenright}{\kern0pt}{\isachardoublequoteclose}\isadelimproof
\endisadelimproof
\isanewline}%
\SNIP{lemma:OclIsTypeOfParameter-Parameter--8}{%
\isadelimproof
\ \ \endisadelimproof
\isatagproof
\isakeywordONE{unfolding}\isamarkupfalse%
\ OclIsTypeOf\isactrlsub P\isactrlsub a\isactrlsub r\isactrlsub a\isactrlsub m\isactrlsub e\isactrlsub t\isactrlsub e\isactrlsub r{\isacharunderscore}{\kern0pt}Parameter\ foundation{\isadigit{1}}{\isadigit{8}}{\isacharprime}{\kern0pt}\ bot{\isacharunderscore}{\kern0pt}option{\isacharunderscore}{\kern0pt}def%
\endisatagproof
\isanewline}%
\SNIP{lemma:OclIsTypeOfParameter-Parameter--9}{%
\isatagproof
\ \ \isakeywordONE{by}\isamarkupfalse%
\ {\isacharparenleft}{\kern0pt}rule\ ext{\isacharcomma}{\kern0pt}\ simp{\isacharparenright}{\kern0pt}\endisatagproof
\isadelimproof
\endisadelimproof
}%
\SNIP{lemma:OclIsTypeOfNumericParameter-NumericParameter--0}{%
\setisabellecontext{Brake{\isacharunderscore}{\kern0pt}System}%
\isakeywordONE{lemma}\isamarkupfalse%
\ OclIsTypeOf\isactrlsub N\isactrlsub u\isactrlsub m\isactrlsub e\isactrlsub r\isactrlsub i\isactrlsub c\isactrlsub P\isactrlsub a\isactrlsub r\isactrlsub a\isactrlsub m\isactrlsub e\isactrlsub t\isactrlsub e\isactrlsub r{\isacharunderscore}{\kern0pt}NumericParameter{\isacharprime}{\kern0pt}{\isacharcolon}{\kern0pt}\isanewline}%
\SNIP{lemma:OclIsTypeOfNumericParameter-NumericParameter--1}{%
\ \ \isakeywordTWO{fixes}\ X\ {\isacharcolon}{\kern0pt}{\isacharcolon}{\kern0pt}\ {\isachardoublequoteopen}NumericParameter{\isachardoublequoteclose}\isanewline}%
\SNIP{lemma:OclIsTypeOfNumericParameter-NumericParameter--2}{%
\ \ \isakeywordTWO{shows}\ {\isachardoublequoteopen}X\ {\isachardot}{\kern0pt}oclIsTypeOf{\isacharparenleft}{\kern0pt}NumericParameter{\isacharparenright}{\kern0pt}\ {\isacharequal}{\kern0pt}\ {\isacharparenleft}{\kern0pt}{\isasymlambda}\ {\isasymtau}\ {\isacharcolon}{\kern0pt}{\isacharcolon}{\kern0pt}\ {\isacharparenleft}{\kern0pt}{\isasymAA}\ st{\isacharparenright}{\kern0pt}{\isachardot}{\kern0pt}\isanewline}%
\SNIP{lemma:OclIsTypeOfNumericParameter-NumericParameter--3}{%
\ \ \ \ \ \ \ \ \ \ \ \ if\ {\isasymtau}\ {\isasymTurnstile}\ {\isasymupsilon}\ X\isanewline}%
\SNIP{lemma:OclIsTypeOfNumericParameter-NumericParameter--4}{%
\ \ \ \ \ \ \ \ \ \ \ \ then\ case\ X\ {\isasymtau}\ of\isanewline}%
\SNIP{lemma:OclIsTypeOfNumericParameter-NumericParameter--5}{%
\ \ \ \ \ \ \ \ \ \ \ \ \ \ \ \ \ \ \ \ {\isasymbottom}\ {\isasymRightarrow}\ invalid\ {\isasymtau}\ {\isacharbar}{\kern0pt}\isanewline}%
\SNIP{lemma:OclIsTypeOfNumericParameter-NumericParameter--6}{%
\ \ \ \ \ \ \ \ \ \ \ \ \ \ \ \ \ \ \ \ {\isacharunderscore}{\kern0pt}\ {\isasymRightarrow}\ true\ {\isasymtau}\isanewline}%
\SNIP{lemma:OclIsTypeOfNumericParameter-NumericParameter--7}{%
\ \ \ \ \ \ \ \ \ \ \ \ else\ invalid\ {\isasymtau}{\isacharparenright}{\kern0pt}{\isachardoublequoteclose}\isadelimproof
\endisadelimproof
\isanewline}%
\SNIP{lemma:OclIsTypeOfNumericParameter-NumericParameter--8}{%
\isadelimproof
\ \ \endisadelimproof
\isatagproof
\isakeywordONE{unfolding}\isamarkupfalse%
\ OclIsTypeOf\isactrlsub N\isactrlsub u\isactrlsub m\isactrlsub e\isactrlsub r\isactrlsub i\isactrlsub c\isactrlsub P\isactrlsub a\isactrlsub r\isactrlsub a\isactrlsub m\isactrlsub e\isactrlsub t\isactrlsub e\isactrlsub r{\isacharunderscore}{\kern0pt}NumericParameter\ foundation{\isadigit{1}}{\isadigit{8}}{\isacharprime}{\kern0pt}\ bot{\isacharunderscore}{\kern0pt}option{\isacharunderscore}{\kern0pt}def%
\endisatagproof
\isanewline}%
\SNIP{lemma:OclIsTypeOfNumericParameter-NumericParameter--9}{%
\isatagproof
\ \ \isakeywordONE{by}\isamarkupfalse%
\ {\isacharparenleft}{\kern0pt}rule\ ext{\isacharcomma}{\kern0pt}\ simp{\isacharparenright}{\kern0pt}\endisatagproof
\isadelimproof
\endisadelimproof
}%
\SNIP{lemma:OclIsTypeOfStringParameter-StringParameter--0}{%
\setisabellecontext{Brake{\isacharunderscore}{\kern0pt}System}%
\isakeywordONE{lemma}\isamarkupfalse%
\ OclIsTypeOf\isactrlsub S\isactrlsub t\isactrlsub r\isactrlsub i\isactrlsub n\isactrlsub g\isactrlsub P\isactrlsub a\isactrlsub r\isactrlsub a\isactrlsub m\isactrlsub e\isactrlsub t\isactrlsub e\isactrlsub r{\isacharunderscore}{\kern0pt}StringParameter{\isacharprime}{\kern0pt}{\isacharcolon}{\kern0pt}\isanewline}%
\SNIP{lemma:OclIsTypeOfStringParameter-StringParameter--1}{%
\ \ \isakeywordTWO{fixes}\ X\ {\isacharcolon}{\kern0pt}{\isacharcolon}{\kern0pt}\ {\isachardoublequoteopen}StringParameter{\isachardoublequoteclose}\isanewline}%
\SNIP{lemma:OclIsTypeOfStringParameter-StringParameter--2}{%
\ \ \isakeywordTWO{shows}\ {\isachardoublequoteopen}X\ {\isachardot}{\kern0pt}oclIsTypeOf{\isacharparenleft}{\kern0pt}StringParameter{\isacharparenright}{\kern0pt}\ {\isacharequal}{\kern0pt}\ {\isacharparenleft}{\kern0pt}{\isasymlambda}\ {\isasymtau}\ {\isacharcolon}{\kern0pt}{\isacharcolon}{\kern0pt}\ {\isacharparenleft}{\kern0pt}{\isasymAA}\ st{\isacharparenright}{\kern0pt}{\isachardot}{\kern0pt}\isanewline}%
\SNIP{lemma:OclIsTypeOfStringParameter-StringParameter--3}{%
\ \ \ \ \ \ \ \ \ \ \ \ if\ {\isasymtau}\ {\isasymTurnstile}\ {\isasymupsilon}\ X\isanewline}%
\SNIP{lemma:OclIsTypeOfStringParameter-StringParameter--4}{%
\ \ \ \ \ \ \ \ \ \ \ \ then\ case\ X\ {\isasymtau}\ of\isanewline}%
\SNIP{lemma:OclIsTypeOfStringParameter-StringParameter--5}{%
\ \ \ \ \ \ \ \ \ \ \ \ \ \ \ \ \ \ \ \ {\isasymbottom}\ {\isasymRightarrow}\ invalid\ {\isasymtau}\ {\isacharbar}{\kern0pt}\isanewline}%
\SNIP{lemma:OclIsTypeOfStringParameter-StringParameter--6}{%
\ \ \ \ \ \ \ \ \ \ \ \ \ \ \ \ \ \ \ \ {\isacharunderscore}{\kern0pt}\ {\isasymRightarrow}\ true\ {\isasymtau}\isanewline}%
\SNIP{lemma:OclIsTypeOfStringParameter-StringParameter--7}{%
\ \ \ \ \ \ \ \ \ \ \ \ else\ invalid\ {\isasymtau}{\isacharparenright}{\kern0pt}{\isachardoublequoteclose}\isadelimproof
\endisadelimproof
\isanewline}%
\SNIP{lemma:OclIsTypeOfStringParameter-StringParameter--8}{%
\isadelimproof
\ \ \endisadelimproof
\isatagproof
\isakeywordONE{unfolding}\isamarkupfalse%
\ OclIsTypeOf\isactrlsub S\isactrlsub t\isactrlsub r\isactrlsub i\isactrlsub n\isactrlsub g\isactrlsub P\isactrlsub a\isactrlsub r\isactrlsub a\isactrlsub m\isactrlsub e\isactrlsub t\isactrlsub e\isactrlsub r{\isacharunderscore}{\kern0pt}StringParameter\ foundation{\isadigit{1}}{\isadigit{8}}{\isacharprime}{\kern0pt}\ bot{\isacharunderscore}{\kern0pt}option{\isacharunderscore}{\kern0pt}def%
\endisatagproof
\isanewline}%
\SNIP{lemma:OclIsTypeOfStringParameter-StringParameter--9}{%
\isatagproof
\ \ \isakeywordONE{by}\isamarkupfalse%
\ {\isacharparenleft}{\kern0pt}rule\ ext{\isacharcomma}{\kern0pt}\ simp{\isacharparenright}{\kern0pt}\endisatagproof
\isadelimproof
\endisadelimproof
}%
\SNIP{lemma:OclIsTypeOfBooleanParameter-BooleanParameter--0}{%
\setisabellecontext{Brake{\isacharunderscore}{\kern0pt}System}%
\isakeywordONE{lemma}\isamarkupfalse%
\ OclIsTypeOf\isactrlsub B\isactrlsub o\isactrlsub o\isactrlsub l\isactrlsub e\isactrlsub a\isactrlsub n\isactrlsub P\isactrlsub a\isactrlsub r\isactrlsub a\isactrlsub m\isactrlsub e\isactrlsub t\isactrlsub e\isactrlsub r{\isacharunderscore}{\kern0pt}BooleanParameter{\isacharprime}{\kern0pt}{\isacharcolon}{\kern0pt}\isanewline}%
\SNIP{lemma:OclIsTypeOfBooleanParameter-BooleanParameter--1}{%
\ \ \isakeywordTWO{fixes}\ X\ {\isacharcolon}{\kern0pt}{\isacharcolon}{\kern0pt}\ {\isachardoublequoteopen}BooleanParameter{\isachardoublequoteclose}\isanewline}%
\SNIP{lemma:OclIsTypeOfBooleanParameter-BooleanParameter--2}{%
\ \ \isakeywordTWO{shows}\ {\isachardoublequoteopen}X\ {\isachardot}{\kern0pt}oclIsTypeOf{\isacharparenleft}{\kern0pt}BooleanParameter{\isacharparenright}{\kern0pt}\ {\isacharequal}{\kern0pt}\ {\isacharparenleft}{\kern0pt}{\isasymlambda}\ {\isasymtau}\ {\isacharcolon}{\kern0pt}{\isacharcolon}{\kern0pt}\ {\isacharparenleft}{\kern0pt}{\isasymAA}\ st{\isacharparenright}{\kern0pt}{\isachardot}{\kern0pt}\isanewline}%
\SNIP{lemma:OclIsTypeOfBooleanParameter-BooleanParameter--3}{%
\ \ \ \ \ \ \ \ \ \ \ \ if\ {\isasymtau}\ {\isasymTurnstile}\ {\isasymupsilon}\ X\isanewline}%
\SNIP{lemma:OclIsTypeOfBooleanParameter-BooleanParameter--4}{%
\ \ \ \ \ \ \ \ \ \ \ \ then\ case\ X\ {\isasymtau}\ of\isanewline}%
\SNIP{lemma:OclIsTypeOfBooleanParameter-BooleanParameter--5}{%
\ \ \ \ \ \ \ \ \ \ \ \ \ \ \ \ \ \ \ \ {\isasymbottom}\ {\isasymRightarrow}\ invalid\ {\isasymtau}\ {\isacharbar}{\kern0pt}\isanewline}%
\SNIP{lemma:OclIsTypeOfBooleanParameter-BooleanParameter--6}{%
\ \ \ \ \ \ \ \ \ \ \ \ \ \ \ \ \ \ \ \ {\isacharunderscore}{\kern0pt}\ {\isasymRightarrow}\ true\ {\isasymtau}\isanewline}%
\SNIP{lemma:OclIsTypeOfBooleanParameter-BooleanParameter--7}{%
\ \ \ \ \ \ \ \ \ \ \ \ else\ invalid\ {\isasymtau}{\isacharparenright}{\kern0pt}{\isachardoublequoteclose}\isadelimproof
\endisadelimproof
\isanewline}%
\SNIP{lemma:OclIsTypeOfBooleanParameter-BooleanParameter--8}{%
\isadelimproof
\ \ \endisadelimproof
\isatagproof
\isakeywordONE{unfolding}\isamarkupfalse%
\ OclIsTypeOf\isactrlsub B\isactrlsub o\isactrlsub o\isactrlsub l\isactrlsub e\isactrlsub a\isactrlsub n\isactrlsub P\isactrlsub a\isactrlsub r\isactrlsub a\isactrlsub m\isactrlsub e\isactrlsub t\isactrlsub e\isactrlsub r{\isacharunderscore}{\kern0pt}BooleanParameter\ foundation{\isadigit{1}}{\isadigit{8}}{\isacharprime}{\kern0pt}\ bot{\isacharunderscore}{\kern0pt}option{\isacharunderscore}{\kern0pt}def%
\endisatagproof
\isanewline}%
\SNIP{lemma:OclIsTypeOfBooleanParameter-BooleanParameter--9}{%
\isatagproof
\ \ \isakeywordONE{by}\isamarkupfalse%
\ {\isacharparenleft}{\kern0pt}rule\ ext{\isacharcomma}{\kern0pt}\ simp{\isacharparenright}{\kern0pt}\endisatagproof
\isadelimproof
\endisadelimproof
}%
\SNIP{interpretation:OclIsTypeOfBrakeSystem-BrakeSystem-0}{%
\setisabellecontext{Brake{\isacharunderscore}{\kern0pt}System}%
\isakeywordONE{interpretation}\isamarkupfalse%
\ OclIsTypeOf\isactrlsub B\isactrlsub r\isactrlsub a\isactrlsub k\isactrlsub e\isactrlsub S\isactrlsub y\isactrlsub s\isactrlsub t\isactrlsub e\isactrlsub m{\isacharunderscore}{\kern0pt}BrakeSystem{\isacharcolon}{\kern0pt}\isanewline}%
\SNIP{interpretation:OclIsTypeOfBrakeSystem-BrakeSystem-1}{%
\ \ \ \ profile{\isacharunderscore}{\kern0pt}mono{\isacharunderscore}{\kern0pt}schemeV\isanewline}%
\SNIP{interpretation:OclIsTypeOfBrakeSystem-BrakeSystem-2}{%
\ \ \ \ {\isachardoublequoteopen}OclIsTypeOf\isactrlsub B\isactrlsub r\isactrlsub a\isactrlsub k\isactrlsub e\isactrlsub S\isactrlsub y\isactrlsub s\isactrlsub t\isactrlsub e\isactrlsub m{\isacharcolon}{\kern0pt}{\isacharcolon}{\kern0pt}BrakeSystem\ {\isasymRightarrow}\ Boolean{\isachardoublequoteclose}\isanewline}%
\SNIP{interpretation:OclIsTypeOfBrakeSystem-BrakeSystem-3}{%
\ \ \ \ {\isachardoublequoteopen}{\isasymlambda}\ {\isacharunderscore}{\kern0pt}{\isacharcolon}{\kern0pt}{\isacharcolon}{\kern0pt}{\isacharparenleft}{\kern0pt}{\isasymlangle}{\isasymlangle}{\isasymT}\isactrlsub B\isactrlsub r\isactrlsub a\isactrlsub k\isactrlsub e\isactrlsub S\isactrlsub y\isactrlsub s\isactrlsub t\isactrlsub e\isactrlsub m{\isasymrangle}\isactrlsub {\isasymbottom}{\isasymrangle}\isactrlsub {\isasymbottom}{\isacharparenright}{\kern0pt}{\isachardot}{\kern0pt}\ {\isasymlfloor}{\isasymlfloor}True{\isasymrfloor}{\isasymrfloor}{\isachardoublequoteclose}\isanewline}%
\SNIP{interpretation:OclIsTypeOfBrakeSystem-BrakeSystem-4}{%
\isadelimproof
\endisadelimproof
\isatagproof
\isakeywordONE{proof}\isamarkupfalse%
\ {\isacharparenleft}{\kern0pt}unfold{\isacharunderscore}{\kern0pt}locales{\isacharcomma}{\kern0pt}%
\endisatagproof
\isanewline}%
\SNIP{interpretation:OclIsTypeOfBrakeSystem-BrakeSystem-5}{%
\isatagproof
\ \ \ \ \ \ \ \ unfold\ OclIsTypeOf\isactrlsub B\isactrlsub r\isactrlsub a\isactrlsub k\isactrlsub e\isactrlsub S\isactrlsub y\isactrlsub s\isactrlsub t\isactrlsub e\isactrlsub m{\isacharunderscore}{\kern0pt}BrakeSystem{\isacharprime}{\kern0pt}\ OclValid{\isacharunderscore}{\kern0pt}def\ true{\isacharunderscore}{\kern0pt}def{\isacharcomma}{\kern0pt}%
\endisatagproof
\isanewline}%
\SNIP{interpretation:OclIsTypeOfBrakeSystem-BrakeSystem-6}{%
\isatagproof
\ \ \ \ \ \ \ \ simp\ add{\isacharcolon}{\kern0pt}\ atomize{\isacharunderscore}{\kern0pt}eq{\isacharcomma}{\kern0pt}\ rule\ ext{\isacharparenright}{\kern0pt}%
\endisatagproof
\isanewline}%
\SNIP{interpretation:OclIsTypeOfBrakeSystem-BrakeSystem-7}{%
\isatagproof
\ \ \isakeywordTHREE{fix}\isamarkupfalse%
\endisatagproof
\isanewline}%
\SNIP{interpretation:OclIsTypeOfBrakeSystem-BrakeSystem-8}{%
\isatagproof
\ \ \ \ x\ {\isacharcolon}{\kern0pt}{\isacharcolon}{\kern0pt}\ {\isachardoublequoteopen}BrakeSystem{\isachardoublequoteclose}\ \isakeywordTWO{and}%
\endisatagproof
\isanewline}%
\SNIP{interpretation:OclIsTypeOfBrakeSystem-BrakeSystem-9}{%
\isatagproof
\ \ \ \ {\isasymtau}\ {\isacharcolon}{\kern0pt}{\isacharcolon}{\kern0pt}\ {\isachardoublequoteopen}{\isasymAA}\ st{\isachardoublequoteclose}%
\endisatagproof
\isanewline}%
\SNIP{interpretation:OclIsTypeOfBrakeSystem-BrakeSystem-10}{%
\isatagproof
\ \ \isakeywordTHREE{show}\isamarkupfalse%
\ {\isachardoublequoteopen}{\isacharparenleft}{\kern0pt}if\ {\isacharparenleft}{\kern0pt}{\isasymupsilon}\ x{\isacharparenright}{\kern0pt}\ {\isasymtau}\ {\isacharequal}{\kern0pt}\ {\isasymlfloor}{\isasymlfloor}True{\isasymrfloor}{\isasymrfloor}%
\endisatagproof
\isanewline}%
\SNIP{interpretation:OclIsTypeOfBrakeSystem-BrakeSystem-11}{%
\isatagproof
\ \ \ \ \ \ \ \ \ \ then\ case\ x\ {\isasymtau}\ of\ {\isasymbottom}\ {\isasymRightarrow}\ invalid\ {\isasymtau}\ {\isacharbar}{\kern0pt}\ {\isasymlfloor}a{\isasymrfloor}\ {\isasymRightarrow}\ {\isasymlfloor}{\isasymlfloor}True{\isasymrfloor}{\isasymrfloor}%
\endisatagproof
\isanewline}%
\SNIP{interpretation:OclIsTypeOfBrakeSystem-BrakeSystem-12}{%
\isatagproof
\ \ \ \ \ \ \ \ \ \ else\ invalid\ {\isasymtau}{\isacharparenright}{\kern0pt}\ {\isacharequal}{\kern0pt}%
\endisatagproof
\isanewline}%
\SNIP{interpretation:OclIsTypeOfBrakeSystem-BrakeSystem-13}{%
\isatagproof
\ \ \ \ \ \ \ \ \ \ \ \ \ \ {\isacharparenleft}{\kern0pt}if\ {\isacharparenleft}{\kern0pt}{\isasymupsilon}\ x{\isacharparenright}{\kern0pt}\ {\isasymtau}\ {\isacharequal}{\kern0pt}\ {\isasymlfloor}{\isasymlfloor}True{\isasymrfloor}{\isasymrfloor}\ then\ {\isasymlfloor}{\isasymlfloor}True{\isasymrfloor}{\isasymrfloor}\ else\ invalid\ {\isasymtau}{\isacharparenright}{\kern0pt}{\isachardoublequoteclose}%
\endisatagproof
\isanewline}%
\SNIP{interpretation:OclIsTypeOfBrakeSystem-BrakeSystem-14}{%
\isatagproof
\ \ \ \ \isakeywordONE{by}\isamarkupfalse%
\ {\isacharparenleft}{\kern0pt}auto\ split{\isacharcolon}{\kern0pt}\ option{\isachardot}{\kern0pt}split{\isacharcomma}{\kern0pt}%
\endisatagproof
\isanewline}%
\SNIP{interpretation:OclIsTypeOfBrakeSystem-BrakeSystem-15}{%
\isatagproof
\ \ \ \ \ \ \ \ metis\ OclValid{\isacharunderscore}{\kern0pt}def\ bot{\isacharunderscore}{\kern0pt}option{\isacharunderscore}{\kern0pt}def\ foundation{\isadigit{1}}{\isadigit{8}}{\isacharprime}{\kern0pt}\ true{\isacharunderscore}{\kern0pt}def{\isacharparenright}{\kern0pt}%
\endisatagproof
\isanewline}%
\SNIP{interpretation:OclIsTypeOfBrakeSystem-BrakeSystem-16}{%
\isatagproof
\isakeywordONE{qed}\isamarkupfalse%
\endisatagproof
\isadelimproof
\endisadelimproof
}%
\SNIP{interpretation:OclIsTypeOfBrakeComponent-BrakeComponent-0}{%
\setisabellecontext{Brake{\isacharunderscore}{\kern0pt}System}%
\isakeywordONE{interpretation}\isamarkupfalse%
\ OclIsTypeOf\isactrlsub B\isactrlsub r\isactrlsub a\isactrlsub k\isactrlsub e\isactrlsub C\isactrlsub o\isactrlsub m\isactrlsub p\isactrlsub o\isactrlsub n\isactrlsub e\isactrlsub n\isactrlsub t{\isacharunderscore}{\kern0pt}BrakeComponent{\isacharcolon}{\kern0pt}\isanewline}%
\SNIP{interpretation:OclIsTypeOfBrakeComponent-BrakeComponent-1}{%
\ \ \ \ profile{\isacharunderscore}{\kern0pt}mono{\isacharunderscore}{\kern0pt}schemeV\isanewline}%
\SNIP{interpretation:OclIsTypeOfBrakeComponent-BrakeComponent-2}{%
\ \ \ \ {\isachardoublequoteopen}OclIsTypeOf\isactrlsub B\isactrlsub r\isactrlsub a\isactrlsub k\isactrlsub e\isactrlsub C\isactrlsub o\isactrlsub m\isactrlsub p\isactrlsub o\isactrlsub n\isactrlsub e\isactrlsub n\isactrlsub t{\isacharcolon}{\kern0pt}{\isacharcolon}{\kern0pt}BrakeComponent\ {\isasymRightarrow}\ Boolean{\isachardoublequoteclose}\isanewline}%
\SNIP{interpretation:OclIsTypeOfBrakeComponent-BrakeComponent-3}{%
\ \ \ \ {\isachardoublequoteopen}{\isasymlambda}\ {\isacharunderscore}{\kern0pt}{\isacharcolon}{\kern0pt}{\isacharcolon}{\kern0pt}{\isacharparenleft}{\kern0pt}{\isasymlangle}{\isasymlangle}{\isasymT}\isactrlsub B\isactrlsub r\isactrlsub a\isactrlsub k\isactrlsub e\isactrlsub C\isactrlsub o\isactrlsub m\isactrlsub p\isactrlsub o\isactrlsub n\isactrlsub e\isactrlsub n\isactrlsub t{\isasymrangle}\isactrlsub {\isasymbottom}{\isasymrangle}\isactrlsub {\isasymbottom}{\isacharparenright}{\kern0pt}{\isachardot}{\kern0pt}\ {\isasymlfloor}{\isasymlfloor}True{\isasymrfloor}{\isasymrfloor}{\isachardoublequoteclose}\isanewline}%
\SNIP{interpretation:OclIsTypeOfBrakeComponent-BrakeComponent-4}{%
\isadelimproof
\endisadelimproof
\isatagproof
\isakeywordONE{proof}\isamarkupfalse%
\ {\isacharparenleft}{\kern0pt}unfold{\isacharunderscore}{\kern0pt}locales{\isacharcomma}{\kern0pt}%
\endisatagproof
\isanewline}%
\SNIP{interpretation:OclIsTypeOfBrakeComponent-BrakeComponent-5}{%
\isatagproof
\ \ \ \ \ \ \ \ unfold\ OclIsTypeOf\isactrlsub B\isactrlsub r\isactrlsub a\isactrlsub k\isactrlsub e\isactrlsub C\isactrlsub o\isactrlsub m\isactrlsub p\isactrlsub o\isactrlsub n\isactrlsub e\isactrlsub n\isactrlsub t{\isacharunderscore}{\kern0pt}BrakeComponent{\isacharprime}{\kern0pt}\ OclValid{\isacharunderscore}{\kern0pt}def\ true{\isacharunderscore}{\kern0pt}def{\isacharcomma}{\kern0pt}%
\endisatagproof
\isanewline}%
\SNIP{interpretation:OclIsTypeOfBrakeComponent-BrakeComponent-6}{%
\isatagproof
\ \ \ \ \ \ \ \ simp\ add{\isacharcolon}{\kern0pt}\ atomize{\isacharunderscore}{\kern0pt}eq{\isacharcomma}{\kern0pt}\ rule\ ext{\isacharparenright}{\kern0pt}%
\endisatagproof
\isanewline}%
\SNIP{interpretation:OclIsTypeOfBrakeComponent-BrakeComponent-7}{%
\isatagproof
\ \ \isakeywordTHREE{fix}\isamarkupfalse%
\endisatagproof
\isanewline}%
\SNIP{interpretation:OclIsTypeOfBrakeComponent-BrakeComponent-8}{%
\isatagproof
\ \ \ \ x\ {\isacharcolon}{\kern0pt}{\isacharcolon}{\kern0pt}\ {\isachardoublequoteopen}BrakeComponent{\isachardoublequoteclose}\ \isakeywordTWO{and}%
\endisatagproof
\isanewline}%
\SNIP{interpretation:OclIsTypeOfBrakeComponent-BrakeComponent-9}{%
\isatagproof
\ \ \ \ {\isasymtau}\ {\isacharcolon}{\kern0pt}{\isacharcolon}{\kern0pt}\ {\isachardoublequoteopen}{\isasymAA}\ st{\isachardoublequoteclose}%
\endisatagproof
\isanewline}%
\SNIP{interpretation:OclIsTypeOfBrakeComponent-BrakeComponent-10}{%
\isatagproof
\ \ \isakeywordTHREE{show}\isamarkupfalse%
\ {\isachardoublequoteopen}{\isacharparenleft}{\kern0pt}if\ {\isacharparenleft}{\kern0pt}{\isasymupsilon}\ x{\isacharparenright}{\kern0pt}\ {\isasymtau}\ {\isacharequal}{\kern0pt}\ {\isasymlfloor}{\isasymlfloor}True{\isasymrfloor}{\isasymrfloor}%
\endisatagproof
\isanewline}%
\SNIP{interpretation:OclIsTypeOfBrakeComponent-BrakeComponent-11}{%
\isatagproof
\ \ \ \ \ \ \ \ \ \ then\ case\ x\ {\isasymtau}\ of\ {\isasymbottom}\ {\isasymRightarrow}\ invalid\ {\isasymtau}\ {\isacharbar}{\kern0pt}\ {\isasymlfloor}a{\isasymrfloor}\ {\isasymRightarrow}\ {\isasymlfloor}{\isasymlfloor}True{\isasymrfloor}{\isasymrfloor}%
\endisatagproof
\isanewline}%
\SNIP{interpretation:OclIsTypeOfBrakeComponent-BrakeComponent-12}{%
\isatagproof
\ \ \ \ \ \ \ \ \ \ else\ invalid\ {\isasymtau}{\isacharparenright}{\kern0pt}\ {\isacharequal}{\kern0pt}%
\endisatagproof
\isanewline}%
\SNIP{interpretation:OclIsTypeOfBrakeComponent-BrakeComponent-13}{%
\isatagproof
\ \ \ \ \ \ \ \ \ \ \ \ \ \ {\isacharparenleft}{\kern0pt}if\ {\isacharparenleft}{\kern0pt}{\isasymupsilon}\ x{\isacharparenright}{\kern0pt}\ {\isasymtau}\ {\isacharequal}{\kern0pt}\ {\isasymlfloor}{\isasymlfloor}True{\isasymrfloor}{\isasymrfloor}\ then\ {\isasymlfloor}{\isasymlfloor}True{\isasymrfloor}{\isasymrfloor}\ else\ invalid\ {\isasymtau}{\isacharparenright}{\kern0pt}{\isachardoublequoteclose}%
\endisatagproof
\isanewline}%
\SNIP{interpretation:OclIsTypeOfBrakeComponent-BrakeComponent-14}{%
\isatagproof
\ \ \ \ \isakeywordONE{by}\isamarkupfalse%
\ {\isacharparenleft}{\kern0pt}auto\ split{\isacharcolon}{\kern0pt}\ option{\isachardot}{\kern0pt}split{\isacharcomma}{\kern0pt}%
\endisatagproof
\isanewline}%
\SNIP{interpretation:OclIsTypeOfBrakeComponent-BrakeComponent-15}{%
\isatagproof
\ \ \ \ \ \ \ \ metis\ OclValid{\isacharunderscore}{\kern0pt}def\ bot{\isacharunderscore}{\kern0pt}option{\isacharunderscore}{\kern0pt}def\ foundation{\isadigit{1}}{\isadigit{8}}{\isacharprime}{\kern0pt}\ true{\isacharunderscore}{\kern0pt}def{\isacharparenright}{\kern0pt}%
\endisatagproof
\isanewline}%
\SNIP{interpretation:OclIsTypeOfBrakeComponent-BrakeComponent-16}{%
\isatagproof
\isakeywordONE{qed}\isamarkupfalse%
\endisatagproof
\isadelimproof
\endisadelimproof
}%
\SNIP{interpretation:OclIsTypeOfABSSensor-ABSSensor-0}{%
\setisabellecontext{Brake{\isacharunderscore}{\kern0pt}System}%
\isakeywordONE{interpretation}\isamarkupfalse%
\ OclIsTypeOf\isactrlsub A\isactrlsub B\isactrlsub S\isactrlsub S\isactrlsub e\isactrlsub n\isactrlsub s\isactrlsub o\isactrlsub r{\isacharunderscore}{\kern0pt}ABSSensor{\isacharcolon}{\kern0pt}\isanewline}%
\SNIP{interpretation:OclIsTypeOfABSSensor-ABSSensor-1}{%
\ \ \ \ profile{\isacharunderscore}{\kern0pt}mono{\isacharunderscore}{\kern0pt}schemeV\isanewline}%
\SNIP{interpretation:OclIsTypeOfABSSensor-ABSSensor-2}{%
\ \ \ \ {\isachardoublequoteopen}OclIsTypeOf\isactrlsub A\isactrlsub B\isactrlsub S\isactrlsub S\isactrlsub e\isactrlsub n\isactrlsub s\isactrlsub o\isactrlsub r{\isacharcolon}{\kern0pt}{\isacharcolon}{\kern0pt}ABSSensor\ {\isasymRightarrow}\ Boolean{\isachardoublequoteclose}\isanewline}%
\SNIP{interpretation:OclIsTypeOfABSSensor-ABSSensor-3}{%
\ \ \ \ {\isachardoublequoteopen}{\isasymlambda}\ {\isacharunderscore}{\kern0pt}{\isacharcolon}{\kern0pt}{\isacharcolon}{\kern0pt}{\isacharparenleft}{\kern0pt}{\isasymlangle}{\isasymlangle}{\isasymT}\isactrlsub A\isactrlsub B\isactrlsub S\isactrlsub S\isactrlsub e\isactrlsub n\isactrlsub s\isactrlsub o\isactrlsub r{\isasymrangle}\isactrlsub {\isasymbottom}{\isasymrangle}\isactrlsub {\isasymbottom}{\isacharparenright}{\kern0pt}{\isachardot}{\kern0pt}\ {\isasymlfloor}{\isasymlfloor}True{\isasymrfloor}{\isasymrfloor}{\isachardoublequoteclose}\isanewline}%
\SNIP{interpretation:OclIsTypeOfABSSensor-ABSSensor-4}{%
\isadelimproof
\endisadelimproof
\isatagproof
\isakeywordONE{proof}\isamarkupfalse%
\ {\isacharparenleft}{\kern0pt}unfold{\isacharunderscore}{\kern0pt}locales{\isacharcomma}{\kern0pt}%
\endisatagproof
\isanewline}%
\SNIP{interpretation:OclIsTypeOfABSSensor-ABSSensor-5}{%
\isatagproof
\ \ \ \ \ \ \ \ unfold\ OclIsTypeOf\isactrlsub A\isactrlsub B\isactrlsub S\isactrlsub S\isactrlsub e\isactrlsub n\isactrlsub s\isactrlsub o\isactrlsub r{\isacharunderscore}{\kern0pt}ABSSensor{\isacharprime}{\kern0pt}\ OclValid{\isacharunderscore}{\kern0pt}def\ true{\isacharunderscore}{\kern0pt}def{\isacharcomma}{\kern0pt}%
\endisatagproof
\isanewline}%
\SNIP{interpretation:OclIsTypeOfABSSensor-ABSSensor-6}{%
\isatagproof
\ \ \ \ \ \ \ \ simp\ add{\isacharcolon}{\kern0pt}\ atomize{\isacharunderscore}{\kern0pt}eq{\isacharcomma}{\kern0pt}\ rule\ ext{\isacharparenright}{\kern0pt}%
\endisatagproof
\isanewline}%
\SNIP{interpretation:OclIsTypeOfABSSensor-ABSSensor-7}{%
\isatagproof
\ \ \isakeywordTHREE{fix}\isamarkupfalse%
\endisatagproof
\isanewline}%
\SNIP{interpretation:OclIsTypeOfABSSensor-ABSSensor-8}{%
\isatagproof
\ \ \ \ x\ {\isacharcolon}{\kern0pt}{\isacharcolon}{\kern0pt}\ {\isachardoublequoteopen}ABSSensor{\isachardoublequoteclose}\ \isakeywordTWO{and}%
\endisatagproof
\isanewline}%
\SNIP{interpretation:OclIsTypeOfABSSensor-ABSSensor-9}{%
\isatagproof
\ \ \ \ {\isasymtau}\ {\isacharcolon}{\kern0pt}{\isacharcolon}{\kern0pt}\ {\isachardoublequoteopen}{\isasymAA}\ st{\isachardoublequoteclose}%
\endisatagproof
\isanewline}%
\SNIP{interpretation:OclIsTypeOfABSSensor-ABSSensor-10}{%
\isatagproof
\ \ \isakeywordTHREE{show}\isamarkupfalse%
\ {\isachardoublequoteopen}{\isacharparenleft}{\kern0pt}if\ {\isacharparenleft}{\kern0pt}{\isasymupsilon}\ x{\isacharparenright}{\kern0pt}\ {\isasymtau}\ {\isacharequal}{\kern0pt}\ {\isasymlfloor}{\isasymlfloor}True{\isasymrfloor}{\isasymrfloor}%
\endisatagproof
\isanewline}%
\SNIP{interpretation:OclIsTypeOfABSSensor-ABSSensor-11}{%
\isatagproof
\ \ \ \ \ \ \ \ \ \ then\ case\ x\ {\isasymtau}\ of\ {\isasymbottom}\ {\isasymRightarrow}\ invalid\ {\isasymtau}\ {\isacharbar}{\kern0pt}\ {\isasymlfloor}a{\isasymrfloor}\ {\isasymRightarrow}\ {\isasymlfloor}{\isasymlfloor}True{\isasymrfloor}{\isasymrfloor}%
\endisatagproof
\isanewline}%
\SNIP{interpretation:OclIsTypeOfABSSensor-ABSSensor-12}{%
\isatagproof
\ \ \ \ \ \ \ \ \ \ else\ invalid\ {\isasymtau}{\isacharparenright}{\kern0pt}\ {\isacharequal}{\kern0pt}%
\endisatagproof
\isanewline}%
\SNIP{interpretation:OclIsTypeOfABSSensor-ABSSensor-13}{%
\isatagproof
\ \ \ \ \ \ \ \ \ \ \ \ \ \ {\isacharparenleft}{\kern0pt}if\ {\isacharparenleft}{\kern0pt}{\isasymupsilon}\ x{\isacharparenright}{\kern0pt}\ {\isasymtau}\ {\isacharequal}{\kern0pt}\ {\isasymlfloor}{\isasymlfloor}True{\isasymrfloor}{\isasymrfloor}\ then\ {\isasymlfloor}{\isasymlfloor}True{\isasymrfloor}{\isasymrfloor}\ else\ invalid\ {\isasymtau}{\isacharparenright}{\kern0pt}{\isachardoublequoteclose}%
\endisatagproof
\isanewline}%
\SNIP{interpretation:OclIsTypeOfABSSensor-ABSSensor-14}{%
\isatagproof
\ \ \ \ \isakeywordONE{by}\isamarkupfalse%
\ {\isacharparenleft}{\kern0pt}auto\ split{\isacharcolon}{\kern0pt}\ option{\isachardot}{\kern0pt}split{\isacharcomma}{\kern0pt}%
\endisatagproof
\isanewline}%
\SNIP{interpretation:OclIsTypeOfABSSensor-ABSSensor-15}{%
\isatagproof
\ \ \ \ \ \ \ \ metis\ OclValid{\isacharunderscore}{\kern0pt}def\ bot{\isacharunderscore}{\kern0pt}option{\isacharunderscore}{\kern0pt}def\ foundation{\isadigit{1}}{\isadigit{8}}{\isacharprime}{\kern0pt}\ true{\isacharunderscore}{\kern0pt}def{\isacharparenright}{\kern0pt}%
\endisatagproof
\isanewline}%
\SNIP{interpretation:OclIsTypeOfABSSensor-ABSSensor-16}{%
\isatagproof
\isakeywordONE{qed}\isamarkupfalse%
\endisatagproof
\isadelimproof
\endisadelimproof
}%
\SNIP{interpretation:OclIsTypeOfBrakeCaliper-BrakeCaliper-0}{%
\setisabellecontext{Brake{\isacharunderscore}{\kern0pt}System}%
\isakeywordONE{interpretation}\isamarkupfalse%
\ OclIsTypeOf\isactrlsub B\isactrlsub r\isactrlsub a\isactrlsub k\isactrlsub e\isactrlsub C\isactrlsub a\isactrlsub l\isactrlsub i\isactrlsub p\isactrlsub e\isactrlsub r{\isacharunderscore}{\kern0pt}BrakeCaliper{\isacharcolon}{\kern0pt}\isanewline}%
\SNIP{interpretation:OclIsTypeOfBrakeCaliper-BrakeCaliper-1}{%
\ \ \ \ profile{\isacharunderscore}{\kern0pt}mono{\isacharunderscore}{\kern0pt}schemeV\isanewline}%
\SNIP{interpretation:OclIsTypeOfBrakeCaliper-BrakeCaliper-2}{%
\ \ \ \ {\isachardoublequoteopen}OclIsTypeOf\isactrlsub B\isactrlsub r\isactrlsub a\isactrlsub k\isactrlsub e\isactrlsub C\isactrlsub a\isactrlsub l\isactrlsub i\isactrlsub p\isactrlsub e\isactrlsub r{\isacharcolon}{\kern0pt}{\isacharcolon}{\kern0pt}BrakeCaliper\ {\isasymRightarrow}\ Boolean{\isachardoublequoteclose}\isanewline}%
\SNIP{interpretation:OclIsTypeOfBrakeCaliper-BrakeCaliper-3}{%
\ \ \ \ {\isachardoublequoteopen}{\isasymlambda}\ {\isacharunderscore}{\kern0pt}{\isacharcolon}{\kern0pt}{\isacharcolon}{\kern0pt}{\isacharparenleft}{\kern0pt}{\isasymlangle}{\isasymlangle}{\isasymT}\isactrlsub B\isactrlsub r\isactrlsub a\isactrlsub k\isactrlsub e\isactrlsub C\isactrlsub a\isactrlsub l\isactrlsub i\isactrlsub p\isactrlsub e\isactrlsub r{\isasymrangle}\isactrlsub {\isasymbottom}{\isasymrangle}\isactrlsub {\isasymbottom}{\isacharparenright}{\kern0pt}{\isachardot}{\kern0pt}\ {\isasymlfloor}{\isasymlfloor}True{\isasymrfloor}{\isasymrfloor}{\isachardoublequoteclose}\isanewline}%
\SNIP{interpretation:OclIsTypeOfBrakeCaliper-BrakeCaliper-4}{%
\isadelimproof
\endisadelimproof
\isatagproof
\isakeywordONE{proof}\isamarkupfalse%
\ {\isacharparenleft}{\kern0pt}unfold{\isacharunderscore}{\kern0pt}locales{\isacharcomma}{\kern0pt}%
\endisatagproof
\isanewline}%
\SNIP{interpretation:OclIsTypeOfBrakeCaliper-BrakeCaliper-5}{%
\isatagproof
\ \ \ \ \ \ \ \ unfold\ OclIsTypeOf\isactrlsub B\isactrlsub r\isactrlsub a\isactrlsub k\isactrlsub e\isactrlsub C\isactrlsub a\isactrlsub l\isactrlsub i\isactrlsub p\isactrlsub e\isactrlsub r{\isacharunderscore}{\kern0pt}BrakeCaliper{\isacharprime}{\kern0pt}\ OclValid{\isacharunderscore}{\kern0pt}def\ true{\isacharunderscore}{\kern0pt}def{\isacharcomma}{\kern0pt}%
\endisatagproof
\isanewline}%
\SNIP{interpretation:OclIsTypeOfBrakeCaliper-BrakeCaliper-6}{%
\isatagproof
\ \ \ \ \ \ \ \ simp\ add{\isacharcolon}{\kern0pt}\ atomize{\isacharunderscore}{\kern0pt}eq{\isacharcomma}{\kern0pt}\ rule\ ext{\isacharparenright}{\kern0pt}%
\endisatagproof
\isanewline}%
\SNIP{interpretation:OclIsTypeOfBrakeCaliper-BrakeCaliper-7}{%
\isatagproof
\ \ \isakeywordTHREE{fix}\isamarkupfalse%
\endisatagproof
\isanewline}%
\SNIP{interpretation:OclIsTypeOfBrakeCaliper-BrakeCaliper-8}{%
\isatagproof
\ \ \ \ x\ {\isacharcolon}{\kern0pt}{\isacharcolon}{\kern0pt}\ {\isachardoublequoteopen}BrakeCaliper{\isachardoublequoteclose}\ \isakeywordTWO{and}%
\endisatagproof
\isanewline}%
\SNIP{interpretation:OclIsTypeOfBrakeCaliper-BrakeCaliper-9}{%
\isatagproof
\ \ \ \ {\isasymtau}\ {\isacharcolon}{\kern0pt}{\isacharcolon}{\kern0pt}\ {\isachardoublequoteopen}{\isasymAA}\ st{\isachardoublequoteclose}%
\endisatagproof
\isanewline}%
\SNIP{interpretation:OclIsTypeOfBrakeCaliper-BrakeCaliper-10}{%
\isatagproof
\ \ \isakeywordTHREE{show}\isamarkupfalse%
\ {\isachardoublequoteopen}{\isacharparenleft}{\kern0pt}if\ {\isacharparenleft}{\kern0pt}{\isasymupsilon}\ x{\isacharparenright}{\kern0pt}\ {\isasymtau}\ {\isacharequal}{\kern0pt}\ {\isasymlfloor}{\isasymlfloor}True{\isasymrfloor}{\isasymrfloor}%
\endisatagproof
\isanewline}%
\SNIP{interpretation:OclIsTypeOfBrakeCaliper-BrakeCaliper-11}{%
\isatagproof
\ \ \ \ \ \ \ \ \ \ then\ case\ x\ {\isasymtau}\ of\ {\isasymbottom}\ {\isasymRightarrow}\ invalid\ {\isasymtau}\ {\isacharbar}{\kern0pt}\ {\isasymlfloor}a{\isasymrfloor}\ {\isasymRightarrow}\ {\isasymlfloor}{\isasymlfloor}True{\isasymrfloor}{\isasymrfloor}%
\endisatagproof
\isanewline}%
\SNIP{interpretation:OclIsTypeOfBrakeCaliper-BrakeCaliper-12}{%
\isatagproof
\ \ \ \ \ \ \ \ \ \ else\ invalid\ {\isasymtau}{\isacharparenright}{\kern0pt}\ {\isacharequal}{\kern0pt}%
\endisatagproof
\isanewline}%
\SNIP{interpretation:OclIsTypeOfBrakeCaliper-BrakeCaliper-13}{%
\isatagproof
\ \ \ \ \ \ \ \ \ \ \ \ \ \ {\isacharparenleft}{\kern0pt}if\ {\isacharparenleft}{\kern0pt}{\isasymupsilon}\ x{\isacharparenright}{\kern0pt}\ {\isasymtau}\ {\isacharequal}{\kern0pt}\ {\isasymlfloor}{\isasymlfloor}True{\isasymrfloor}{\isasymrfloor}\ then\ {\isasymlfloor}{\isasymlfloor}True{\isasymrfloor}{\isasymrfloor}\ else\ invalid\ {\isasymtau}{\isacharparenright}{\kern0pt}{\isachardoublequoteclose}%
\endisatagproof
\isanewline}%
\SNIP{interpretation:OclIsTypeOfBrakeCaliper-BrakeCaliper-14}{%
\isatagproof
\ \ \ \ \isakeywordONE{by}\isamarkupfalse%
\ {\isacharparenleft}{\kern0pt}auto\ split{\isacharcolon}{\kern0pt}\ option{\isachardot}{\kern0pt}split{\isacharcomma}{\kern0pt}%
\endisatagproof
\isanewline}%
\SNIP{interpretation:OclIsTypeOfBrakeCaliper-BrakeCaliper-15}{%
\isatagproof
\ \ \ \ \ \ \ \ metis\ OclValid{\isacharunderscore}{\kern0pt}def\ bot{\isacharunderscore}{\kern0pt}option{\isacharunderscore}{\kern0pt}def\ foundation{\isadigit{1}}{\isadigit{8}}{\isacharprime}{\kern0pt}\ true{\isacharunderscore}{\kern0pt}def{\isacharparenright}{\kern0pt}%
\endisatagproof
\isanewline}%
\SNIP{interpretation:OclIsTypeOfBrakeCaliper-BrakeCaliper-16}{%
\isatagproof
\isakeywordONE{qed}\isamarkupfalse%
\endisatagproof
\isadelimproof
\endisadelimproof
}%
\SNIP{interpretation:OclIsTypeOfBrakeHose-BrakeHose-0}{%
\setisabellecontext{Brake{\isacharunderscore}{\kern0pt}System}%
\isakeywordONE{interpretation}\isamarkupfalse%
\ OclIsTypeOf\isactrlsub B\isactrlsub r\isactrlsub a\isactrlsub k\isactrlsub e\isactrlsub H\isactrlsub o\isactrlsub s\isactrlsub e{\isacharunderscore}{\kern0pt}BrakeHose{\isacharcolon}{\kern0pt}\isanewline}%
\SNIP{interpretation:OclIsTypeOfBrakeHose-BrakeHose-1}{%
\ \ \ \ profile{\isacharunderscore}{\kern0pt}mono{\isacharunderscore}{\kern0pt}schemeV\isanewline}%
\SNIP{interpretation:OclIsTypeOfBrakeHose-BrakeHose-2}{%
\ \ \ \ {\isachardoublequoteopen}OclIsTypeOf\isactrlsub B\isactrlsub r\isactrlsub a\isactrlsub k\isactrlsub e\isactrlsub H\isactrlsub o\isactrlsub s\isactrlsub e{\isacharcolon}{\kern0pt}{\isacharcolon}{\kern0pt}BrakeHose\ {\isasymRightarrow}\ Boolean{\isachardoublequoteclose}\isanewline}%
\SNIP{interpretation:OclIsTypeOfBrakeHose-BrakeHose-3}{%
\ \ \ \ {\isachardoublequoteopen}{\isasymlambda}\ {\isacharunderscore}{\kern0pt}{\isacharcolon}{\kern0pt}{\isacharcolon}{\kern0pt}{\isacharparenleft}{\kern0pt}{\isasymlangle}{\isasymlangle}{\isasymT}\isactrlsub B\isactrlsub r\isactrlsub a\isactrlsub k\isactrlsub e\isactrlsub H\isactrlsub o\isactrlsub s\isactrlsub e{\isasymrangle}\isactrlsub {\isasymbottom}{\isasymrangle}\isactrlsub {\isasymbottom}{\isacharparenright}{\kern0pt}{\isachardot}{\kern0pt}\ {\isasymlfloor}{\isasymlfloor}True{\isasymrfloor}{\isasymrfloor}{\isachardoublequoteclose}\isanewline}%
\SNIP{interpretation:OclIsTypeOfBrakeHose-BrakeHose-4}{%
\isadelimproof
\endisadelimproof
\isatagproof
\isakeywordONE{proof}\isamarkupfalse%
\ {\isacharparenleft}{\kern0pt}unfold{\isacharunderscore}{\kern0pt}locales{\isacharcomma}{\kern0pt}%
\endisatagproof
\isanewline}%
\SNIP{interpretation:OclIsTypeOfBrakeHose-BrakeHose-5}{%
\isatagproof
\ \ \ \ \ \ \ \ unfold\ OclIsTypeOf\isactrlsub B\isactrlsub r\isactrlsub a\isactrlsub k\isactrlsub e\isactrlsub H\isactrlsub o\isactrlsub s\isactrlsub e{\isacharunderscore}{\kern0pt}BrakeHose{\isacharprime}{\kern0pt}\ OclValid{\isacharunderscore}{\kern0pt}def\ true{\isacharunderscore}{\kern0pt}def{\isacharcomma}{\kern0pt}%
\endisatagproof
\isanewline}%
\SNIP{interpretation:OclIsTypeOfBrakeHose-BrakeHose-6}{%
\isatagproof
\ \ \ \ \ \ \ \ simp\ add{\isacharcolon}{\kern0pt}\ atomize{\isacharunderscore}{\kern0pt}eq{\isacharcomma}{\kern0pt}\ rule\ ext{\isacharparenright}{\kern0pt}%
\endisatagproof
\isanewline}%
\SNIP{interpretation:OclIsTypeOfBrakeHose-BrakeHose-7}{%
\isatagproof
\ \ \isakeywordTHREE{fix}\isamarkupfalse%
\endisatagproof
\isanewline}%
\SNIP{interpretation:OclIsTypeOfBrakeHose-BrakeHose-8}{%
\isatagproof
\ \ \ \ x\ {\isacharcolon}{\kern0pt}{\isacharcolon}{\kern0pt}\ {\isachardoublequoteopen}BrakeHose{\isachardoublequoteclose}\ \isakeywordTWO{and}%
\endisatagproof
\isanewline}%
\SNIP{interpretation:OclIsTypeOfBrakeHose-BrakeHose-9}{%
\isatagproof
\ \ \ \ {\isasymtau}\ {\isacharcolon}{\kern0pt}{\isacharcolon}{\kern0pt}\ {\isachardoublequoteopen}{\isasymAA}\ st{\isachardoublequoteclose}%
\endisatagproof
\isanewline}%
\SNIP{interpretation:OclIsTypeOfBrakeHose-BrakeHose-10}{%
\isatagproof
\ \ \isakeywordTHREE{show}\isamarkupfalse%
\ {\isachardoublequoteopen}{\isacharparenleft}{\kern0pt}if\ {\isacharparenleft}{\kern0pt}{\isasymupsilon}\ x{\isacharparenright}{\kern0pt}\ {\isasymtau}\ {\isacharequal}{\kern0pt}\ {\isasymlfloor}{\isasymlfloor}True{\isasymrfloor}{\isasymrfloor}%
\endisatagproof
\isanewline}%
\SNIP{interpretation:OclIsTypeOfBrakeHose-BrakeHose-11}{%
\isatagproof
\ \ \ \ \ \ \ \ \ \ then\ case\ x\ {\isasymtau}\ of\ {\isasymbottom}\ {\isasymRightarrow}\ invalid\ {\isasymtau}\ {\isacharbar}{\kern0pt}\ {\isasymlfloor}a{\isasymrfloor}\ {\isasymRightarrow}\ {\isasymlfloor}{\isasymlfloor}True{\isasymrfloor}{\isasymrfloor}%
\endisatagproof
\isanewline}%
\SNIP{interpretation:OclIsTypeOfBrakeHose-BrakeHose-12}{%
\isatagproof
\ \ \ \ \ \ \ \ \ \ else\ invalid\ {\isasymtau}{\isacharparenright}{\kern0pt}\ {\isacharequal}{\kern0pt}%
\endisatagproof
\isanewline}%
\SNIP{interpretation:OclIsTypeOfBrakeHose-BrakeHose-13}{%
\isatagproof
\ \ \ \ \ \ \ \ \ \ \ \ \ \ {\isacharparenleft}{\kern0pt}if\ {\isacharparenleft}{\kern0pt}{\isasymupsilon}\ x{\isacharparenright}{\kern0pt}\ {\isasymtau}\ {\isacharequal}{\kern0pt}\ {\isasymlfloor}{\isasymlfloor}True{\isasymrfloor}{\isasymrfloor}\ then\ {\isasymlfloor}{\isasymlfloor}True{\isasymrfloor}{\isasymrfloor}\ else\ invalid\ {\isasymtau}{\isacharparenright}{\kern0pt}{\isachardoublequoteclose}%
\endisatagproof
\isanewline}%
\SNIP{interpretation:OclIsTypeOfBrakeHose-BrakeHose-14}{%
\isatagproof
\ \ \ \ \isakeywordONE{by}\isamarkupfalse%
\ {\isacharparenleft}{\kern0pt}auto\ split{\isacharcolon}{\kern0pt}\ option{\isachardot}{\kern0pt}split{\isacharcomma}{\kern0pt}%
\endisatagproof
\isanewline}%
\SNIP{interpretation:OclIsTypeOfBrakeHose-BrakeHose-15}{%
\isatagproof
\ \ \ \ \ \ \ \ metis\ OclValid{\isacharunderscore}{\kern0pt}def\ bot{\isacharunderscore}{\kern0pt}option{\isacharunderscore}{\kern0pt}def\ foundation{\isadigit{1}}{\isadigit{8}}{\isacharprime}{\kern0pt}\ true{\isacharunderscore}{\kern0pt}def{\isacharparenright}{\kern0pt}%
\endisatagproof
\isanewline}%
\SNIP{interpretation:OclIsTypeOfBrakeHose-BrakeHose-16}{%
\isatagproof
\isakeywordONE{qed}\isamarkupfalse%
\endisatagproof
\isadelimproof
\endisadelimproof
}%
\SNIP{interpretation:OclIsTypeOfBrakeDisk-BrakeDisk-0}{%
\setisabellecontext{Brake{\isacharunderscore}{\kern0pt}System}%
\isakeywordONE{interpretation}\isamarkupfalse%
\ OclIsTypeOf\isactrlsub B\isactrlsub r\isactrlsub a\isactrlsub k\isactrlsub e\isactrlsub D\isactrlsub i\isactrlsub s\isactrlsub k{\isacharunderscore}{\kern0pt}BrakeDisk{\isacharcolon}{\kern0pt}\isanewline}%
\SNIP{interpretation:OclIsTypeOfBrakeDisk-BrakeDisk-1}{%
\ \ \ \ profile{\isacharunderscore}{\kern0pt}mono{\isacharunderscore}{\kern0pt}schemeV\isanewline}%
\SNIP{interpretation:OclIsTypeOfBrakeDisk-BrakeDisk-2}{%
\ \ \ \ {\isachardoublequoteopen}OclIsTypeOf\isactrlsub B\isactrlsub r\isactrlsub a\isactrlsub k\isactrlsub e\isactrlsub D\isactrlsub i\isactrlsub s\isactrlsub k{\isacharcolon}{\kern0pt}{\isacharcolon}{\kern0pt}BrakeDisk\ {\isasymRightarrow}\ Boolean{\isachardoublequoteclose}\isanewline}%
\SNIP{interpretation:OclIsTypeOfBrakeDisk-BrakeDisk-3}{%
\ \ \ \ {\isachardoublequoteopen}{\isasymlambda}\ {\isacharunderscore}{\kern0pt}{\isacharcolon}{\kern0pt}{\isacharcolon}{\kern0pt}{\isacharparenleft}{\kern0pt}{\isasymlangle}{\isasymlangle}{\isasymT}\isactrlsub B\isactrlsub r\isactrlsub a\isactrlsub k\isactrlsub e\isactrlsub D\isactrlsub i\isactrlsub s\isactrlsub k{\isasymrangle}\isactrlsub {\isasymbottom}{\isasymrangle}\isactrlsub {\isasymbottom}{\isacharparenright}{\kern0pt}{\isachardot}{\kern0pt}\ {\isasymlfloor}{\isasymlfloor}True{\isasymrfloor}{\isasymrfloor}{\isachardoublequoteclose}\isanewline}%
\SNIP{interpretation:OclIsTypeOfBrakeDisk-BrakeDisk-4}{%
\isadelimproof
\endisadelimproof
\isatagproof
\isakeywordONE{proof}\isamarkupfalse%
\ {\isacharparenleft}{\kern0pt}unfold{\isacharunderscore}{\kern0pt}locales{\isacharcomma}{\kern0pt}%
\endisatagproof
\isanewline}%
\SNIP{interpretation:OclIsTypeOfBrakeDisk-BrakeDisk-5}{%
\isatagproof
\ \ \ \ \ \ \ \ unfold\ OclIsTypeOf\isactrlsub B\isactrlsub r\isactrlsub a\isactrlsub k\isactrlsub e\isactrlsub D\isactrlsub i\isactrlsub s\isactrlsub k{\isacharunderscore}{\kern0pt}BrakeDisk{\isacharprime}{\kern0pt}\ OclValid{\isacharunderscore}{\kern0pt}def\ true{\isacharunderscore}{\kern0pt}def{\isacharcomma}{\kern0pt}%
\endisatagproof
\isanewline}%
\SNIP{interpretation:OclIsTypeOfBrakeDisk-BrakeDisk-6}{%
\isatagproof
\ \ \ \ \ \ \ \ simp\ add{\isacharcolon}{\kern0pt}\ atomize{\isacharunderscore}{\kern0pt}eq{\isacharcomma}{\kern0pt}\ rule\ ext{\isacharparenright}{\kern0pt}%
\endisatagproof
\isanewline}%
\SNIP{interpretation:OclIsTypeOfBrakeDisk-BrakeDisk-7}{%
\isatagproof
\ \ \isakeywordTHREE{fix}\isamarkupfalse%
\endisatagproof
\isanewline}%
\SNIP{interpretation:OclIsTypeOfBrakeDisk-BrakeDisk-8}{%
\isatagproof
\ \ \ \ x\ {\isacharcolon}{\kern0pt}{\isacharcolon}{\kern0pt}\ {\isachardoublequoteopen}BrakeDisk{\isachardoublequoteclose}\ \isakeywordTWO{and}%
\endisatagproof
\isanewline}%
\SNIP{interpretation:OclIsTypeOfBrakeDisk-BrakeDisk-9}{%
\isatagproof
\ \ \ \ {\isasymtau}\ {\isacharcolon}{\kern0pt}{\isacharcolon}{\kern0pt}\ {\isachardoublequoteopen}{\isasymAA}\ st{\isachardoublequoteclose}%
\endisatagproof
\isanewline}%
\SNIP{interpretation:OclIsTypeOfBrakeDisk-BrakeDisk-10}{%
\isatagproof
\ \ \isakeywordTHREE{show}\isamarkupfalse%
\ {\isachardoublequoteopen}{\isacharparenleft}{\kern0pt}if\ {\isacharparenleft}{\kern0pt}{\isasymupsilon}\ x{\isacharparenright}{\kern0pt}\ {\isasymtau}\ {\isacharequal}{\kern0pt}\ {\isasymlfloor}{\isasymlfloor}True{\isasymrfloor}{\isasymrfloor}%
\endisatagproof
\isanewline}%
\SNIP{interpretation:OclIsTypeOfBrakeDisk-BrakeDisk-11}{%
\isatagproof
\ \ \ \ \ \ \ \ \ \ then\ case\ x\ {\isasymtau}\ of\ {\isasymbottom}\ {\isasymRightarrow}\ invalid\ {\isasymtau}\ {\isacharbar}{\kern0pt}\ {\isasymlfloor}a{\isasymrfloor}\ {\isasymRightarrow}\ {\isasymlfloor}{\isasymlfloor}True{\isasymrfloor}{\isasymrfloor}%
\endisatagproof
\isanewline}%
\SNIP{interpretation:OclIsTypeOfBrakeDisk-BrakeDisk-12}{%
\isatagproof
\ \ \ \ \ \ \ \ \ \ else\ invalid\ {\isasymtau}{\isacharparenright}{\kern0pt}\ {\isacharequal}{\kern0pt}%
\endisatagproof
\isanewline}%
\SNIP{interpretation:OclIsTypeOfBrakeDisk-BrakeDisk-13}{%
\isatagproof
\ \ \ \ \ \ \ \ \ \ \ \ \ \ {\isacharparenleft}{\kern0pt}if\ {\isacharparenleft}{\kern0pt}{\isasymupsilon}\ x{\isacharparenright}{\kern0pt}\ {\isasymtau}\ {\isacharequal}{\kern0pt}\ {\isasymlfloor}{\isasymlfloor}True{\isasymrfloor}{\isasymrfloor}\ then\ {\isasymlfloor}{\isasymlfloor}True{\isasymrfloor}{\isasymrfloor}\ else\ invalid\ {\isasymtau}{\isacharparenright}{\kern0pt}{\isachardoublequoteclose}%
\endisatagproof
\isanewline}%
\SNIP{interpretation:OclIsTypeOfBrakeDisk-BrakeDisk-14}{%
\isatagproof
\ \ \ \ \isakeywordONE{by}\isamarkupfalse%
\ {\isacharparenleft}{\kern0pt}auto\ split{\isacharcolon}{\kern0pt}\ option{\isachardot}{\kern0pt}split{\isacharcomma}{\kern0pt}%
\endisatagproof
\isanewline}%
\SNIP{interpretation:OclIsTypeOfBrakeDisk-BrakeDisk-15}{%
\isatagproof
\ \ \ \ \ \ \ \ metis\ OclValid{\isacharunderscore}{\kern0pt}def\ bot{\isacharunderscore}{\kern0pt}option{\isacharunderscore}{\kern0pt}def\ foundation{\isadigit{1}}{\isadigit{8}}{\isacharprime}{\kern0pt}\ true{\isacharunderscore}{\kern0pt}def{\isacharparenright}{\kern0pt}%
\endisatagproof
\isanewline}%
\SNIP{interpretation:OclIsTypeOfBrakeDisk-BrakeDisk-16}{%
\isatagproof
\isakeywordONE{qed}\isamarkupfalse%
\endisatagproof
\isadelimproof
\endisadelimproof
}%
\SNIP{interpretation:OclIsTypeOfBrakePad-BrakePad-0}{%
\setisabellecontext{Brake{\isacharunderscore}{\kern0pt}System}%
\isakeywordONE{interpretation}\isamarkupfalse%
\ OclIsTypeOf\isactrlsub B\isactrlsub r\isactrlsub a\isactrlsub k\isactrlsub e\isactrlsub P\isactrlsub a\isactrlsub d{\isacharunderscore}{\kern0pt}BrakePad{\isacharcolon}{\kern0pt}\isanewline}%
\SNIP{interpretation:OclIsTypeOfBrakePad-BrakePad-1}{%
\ \ \ \ profile{\isacharunderscore}{\kern0pt}mono{\isacharunderscore}{\kern0pt}schemeV\isanewline}%
\SNIP{interpretation:OclIsTypeOfBrakePad-BrakePad-2}{%
\ \ \ \ {\isachardoublequoteopen}OclIsTypeOf\isactrlsub B\isactrlsub r\isactrlsub a\isactrlsub k\isactrlsub e\isactrlsub P\isactrlsub a\isactrlsub d{\isacharcolon}{\kern0pt}{\isacharcolon}{\kern0pt}BrakePad\ {\isasymRightarrow}\ Boolean{\isachardoublequoteclose}\isanewline}%
\SNIP{interpretation:OclIsTypeOfBrakePad-BrakePad-3}{%
\ \ \ \ {\isachardoublequoteopen}{\isasymlambda}\ {\isacharunderscore}{\kern0pt}{\isacharcolon}{\kern0pt}{\isacharcolon}{\kern0pt}{\isacharparenleft}{\kern0pt}{\isasymlangle}{\isasymlangle}{\isasymT}\isactrlsub B\isactrlsub r\isactrlsub a\isactrlsub k\isactrlsub e\isactrlsub P\isactrlsub a\isactrlsub d{\isasymrangle}\isactrlsub {\isasymbottom}{\isasymrangle}\isactrlsub {\isasymbottom}{\isacharparenright}{\kern0pt}{\isachardot}{\kern0pt}\ {\isasymlfloor}{\isasymlfloor}True{\isasymrfloor}{\isasymrfloor}{\isachardoublequoteclose}\isanewline}%
\SNIP{interpretation:OclIsTypeOfBrakePad-BrakePad-4}{%
\isadelimproof
\endisadelimproof
\isatagproof
\isakeywordONE{proof}\isamarkupfalse%
\ {\isacharparenleft}{\kern0pt}unfold{\isacharunderscore}{\kern0pt}locales{\isacharcomma}{\kern0pt}%
\endisatagproof
\isanewline}%
\SNIP{interpretation:OclIsTypeOfBrakePad-BrakePad-5}{%
\isatagproof
\ \ \ \ \ \ \ \ unfold\ OclIsTypeOf\isactrlsub B\isactrlsub r\isactrlsub a\isactrlsub k\isactrlsub e\isactrlsub P\isactrlsub a\isactrlsub d{\isacharunderscore}{\kern0pt}BrakePad{\isacharprime}{\kern0pt}\ OclValid{\isacharunderscore}{\kern0pt}def\ true{\isacharunderscore}{\kern0pt}def{\isacharcomma}{\kern0pt}%
\endisatagproof
\isanewline}%
\SNIP{interpretation:OclIsTypeOfBrakePad-BrakePad-6}{%
\isatagproof
\ \ \ \ \ \ \ \ simp\ add{\isacharcolon}{\kern0pt}\ atomize{\isacharunderscore}{\kern0pt}eq{\isacharcomma}{\kern0pt}\ rule\ ext{\isacharparenright}{\kern0pt}%
\endisatagproof
\isanewline}%
\SNIP{interpretation:OclIsTypeOfBrakePad-BrakePad-7}{%
\isatagproof
\ \ \isakeywordTHREE{fix}\isamarkupfalse%
\endisatagproof
\isanewline}%
\SNIP{interpretation:OclIsTypeOfBrakePad-BrakePad-8}{%
\isatagproof
\ \ \ \ x\ {\isacharcolon}{\kern0pt}{\isacharcolon}{\kern0pt}\ {\isachardoublequoteopen}BrakePad{\isachardoublequoteclose}\ \isakeywordTWO{and}%
\endisatagproof
\isanewline}%
\SNIP{interpretation:OclIsTypeOfBrakePad-BrakePad-9}{%
\isatagproof
\ \ \ \ {\isasymtau}\ {\isacharcolon}{\kern0pt}{\isacharcolon}{\kern0pt}\ {\isachardoublequoteopen}{\isasymAA}\ st{\isachardoublequoteclose}%
\endisatagproof
\isanewline}%
\SNIP{interpretation:OclIsTypeOfBrakePad-BrakePad-10}{%
\isatagproof
\ \ \isakeywordTHREE{show}\isamarkupfalse%
\ {\isachardoublequoteopen}{\isacharparenleft}{\kern0pt}if\ {\isacharparenleft}{\kern0pt}{\isasymupsilon}\ x{\isacharparenright}{\kern0pt}\ {\isasymtau}\ {\isacharequal}{\kern0pt}\ {\isasymlfloor}{\isasymlfloor}True{\isasymrfloor}{\isasymrfloor}%
\endisatagproof
\isanewline}%
\SNIP{interpretation:OclIsTypeOfBrakePad-BrakePad-11}{%
\isatagproof
\ \ \ \ \ \ \ \ \ \ then\ case\ x\ {\isasymtau}\ of\ {\isasymbottom}\ {\isasymRightarrow}\ invalid\ {\isasymtau}\ {\isacharbar}{\kern0pt}\ {\isasymlfloor}a{\isasymrfloor}\ {\isasymRightarrow}\ {\isasymlfloor}{\isasymlfloor}True{\isasymrfloor}{\isasymrfloor}%
\endisatagproof
\isanewline}%
\SNIP{interpretation:OclIsTypeOfBrakePad-BrakePad-12}{%
\isatagproof
\ \ \ \ \ \ \ \ \ \ else\ invalid\ {\isasymtau}{\isacharparenright}{\kern0pt}\ {\isacharequal}{\kern0pt}%
\endisatagproof
\isanewline}%
\SNIP{interpretation:OclIsTypeOfBrakePad-BrakePad-13}{%
\isatagproof
\ \ \ \ \ \ \ \ \ \ \ \ \ \ {\isacharparenleft}{\kern0pt}if\ {\isacharparenleft}{\kern0pt}{\isasymupsilon}\ x{\isacharparenright}{\kern0pt}\ {\isasymtau}\ {\isacharequal}{\kern0pt}\ {\isasymlfloor}{\isasymlfloor}True{\isasymrfloor}{\isasymrfloor}\ then\ {\isasymlfloor}{\isasymlfloor}True{\isasymrfloor}{\isasymrfloor}\ else\ invalid\ {\isasymtau}{\isacharparenright}{\kern0pt}{\isachardoublequoteclose}%
\endisatagproof
\isanewline}%
\SNIP{interpretation:OclIsTypeOfBrakePad-BrakePad-14}{%
\isatagproof
\ \ \ \ \isakeywordONE{by}\isamarkupfalse%
\ {\isacharparenleft}{\kern0pt}auto\ split{\isacharcolon}{\kern0pt}\ option{\isachardot}{\kern0pt}split{\isacharcomma}{\kern0pt}%
\endisatagproof
\isanewline}%
\SNIP{interpretation:OclIsTypeOfBrakePad-BrakePad-15}{%
\isatagproof
\ \ \ \ \ \ \ \ metis\ OclValid{\isacharunderscore}{\kern0pt}def\ bot{\isacharunderscore}{\kern0pt}option{\isacharunderscore}{\kern0pt}def\ foundation{\isadigit{1}}{\isadigit{8}}{\isacharprime}{\kern0pt}\ true{\isacharunderscore}{\kern0pt}def{\isacharparenright}{\kern0pt}%
\endisatagproof
\isanewline}%
\SNIP{interpretation:OclIsTypeOfBrakePad-BrakePad-16}{%
\isatagproof
\isakeywordONE{qed}\isamarkupfalse%
\endisatagproof
\isadelimproof
\endisadelimproof
}%
\SNIP{interpretation:OclIsTypeOfCAD-Model-CAD-Model-0}{%
\setisabellecontext{Brake{\isacharunderscore}{\kern0pt}System}%
\isakeywordONE{interpretation}\isamarkupfalse%
\ OclIsTypeOf\isactrlsub C\isactrlsub A\isactrlsub D\isactrlsub {\isacharunderscore}{\kern0pt}\isactrlsub M\isactrlsub o\isactrlsub d\isactrlsub e\isactrlsub l{\isacharunderscore}{\kern0pt}CAD{\isacharunderscore}{\kern0pt}Model{\isacharcolon}{\kern0pt}\isanewline}%
\SNIP{interpretation:OclIsTypeOfCAD-Model-CAD-Model-1}{%
\ \ \ \ profile{\isacharunderscore}{\kern0pt}mono{\isacharunderscore}{\kern0pt}schemeV\isanewline}%
\SNIP{interpretation:OclIsTypeOfCAD-Model-CAD-Model-2}{%
\ \ \ \ {\isachardoublequoteopen}OclIsTypeOf\isactrlsub C\isactrlsub A\isactrlsub D\isactrlsub {\isacharunderscore}{\kern0pt}\isactrlsub M\isactrlsub o\isactrlsub d\isactrlsub e\isactrlsub l{\isacharcolon}{\kern0pt}{\isacharcolon}{\kern0pt}CAD{\isacharunderscore}{\kern0pt}Model\ {\isasymRightarrow}\ Boolean{\isachardoublequoteclose}\isanewline}%
\SNIP{interpretation:OclIsTypeOfCAD-Model-CAD-Model-3}{%
\ \ \ \ {\isachardoublequoteopen}{\isasymlambda}\ {\isacharunderscore}{\kern0pt}{\isacharcolon}{\kern0pt}{\isacharcolon}{\kern0pt}{\isacharparenleft}{\kern0pt}{\isasymlangle}{\isasymlangle}{\isasymT}\isactrlsub C\isactrlsub A\isactrlsub D\isactrlsub {\isacharunderscore}{\kern0pt}\isactrlsub M\isactrlsub o\isactrlsub d\isactrlsub e\isactrlsub l{\isasymrangle}\isactrlsub {\isasymbottom}{\isasymrangle}\isactrlsub {\isasymbottom}{\isacharparenright}{\kern0pt}{\isachardot}{\kern0pt}\ {\isasymlfloor}{\isasymlfloor}True{\isasymrfloor}{\isasymrfloor}{\isachardoublequoteclose}\isanewline}%
\SNIP{interpretation:OclIsTypeOfCAD-Model-CAD-Model-4}{%
\isadelimproof
\endisadelimproof
\isatagproof
\isakeywordONE{proof}\isamarkupfalse%
\ {\isacharparenleft}{\kern0pt}unfold{\isacharunderscore}{\kern0pt}locales{\isacharcomma}{\kern0pt}%
\endisatagproof
\isanewline}%
\SNIP{interpretation:OclIsTypeOfCAD-Model-CAD-Model-5}{%
\isatagproof
\ \ \ \ \ \ \ \ unfold\ OclIsTypeOf\isactrlsub C\isactrlsub A\isactrlsub D\isactrlsub {\isacharunderscore}{\kern0pt}\isactrlsub M\isactrlsub o\isactrlsub d\isactrlsub e\isactrlsub l{\isacharunderscore}{\kern0pt}CAD{\isacharunderscore}{\kern0pt}Model{\isacharprime}{\kern0pt}\ OclValid{\isacharunderscore}{\kern0pt}def\ true{\isacharunderscore}{\kern0pt}def{\isacharcomma}{\kern0pt}%
\endisatagproof
\isanewline}%
\SNIP{interpretation:OclIsTypeOfCAD-Model-CAD-Model-6}{%
\isatagproof
\ \ \ \ \ \ \ \ simp\ add{\isacharcolon}{\kern0pt}\ atomize{\isacharunderscore}{\kern0pt}eq{\isacharcomma}{\kern0pt}\ rule\ ext{\isacharparenright}{\kern0pt}%
\endisatagproof
\isanewline}%
\SNIP{interpretation:OclIsTypeOfCAD-Model-CAD-Model-7}{%
\isatagproof
\ \ \isakeywordTHREE{fix}\isamarkupfalse%
\endisatagproof
\isanewline}%
\SNIP{interpretation:OclIsTypeOfCAD-Model-CAD-Model-8}{%
\isatagproof
\ \ \ \ x\ {\isacharcolon}{\kern0pt}{\isacharcolon}{\kern0pt}\ {\isachardoublequoteopen}CAD{\isacharunderscore}{\kern0pt}Model{\isachardoublequoteclose}\ \isakeywordTWO{and}%
\endisatagproof
\isanewline}%
\SNIP{interpretation:OclIsTypeOfCAD-Model-CAD-Model-9}{%
\isatagproof
\ \ \ \ {\isasymtau}\ {\isacharcolon}{\kern0pt}{\isacharcolon}{\kern0pt}\ {\isachardoublequoteopen}{\isasymAA}\ st{\isachardoublequoteclose}%
\endisatagproof
\isanewline}%
\SNIP{interpretation:OclIsTypeOfCAD-Model-CAD-Model-10}{%
\isatagproof
\ \ \isakeywordTHREE{show}\isamarkupfalse%
\ {\isachardoublequoteopen}{\isacharparenleft}{\kern0pt}if\ {\isacharparenleft}{\kern0pt}{\isasymupsilon}\ x{\isacharparenright}{\kern0pt}\ {\isasymtau}\ {\isacharequal}{\kern0pt}\ {\isasymlfloor}{\isasymlfloor}True{\isasymrfloor}{\isasymrfloor}%
\endisatagproof
\isanewline}%
\SNIP{interpretation:OclIsTypeOfCAD-Model-CAD-Model-11}{%
\isatagproof
\ \ \ \ \ \ \ \ \ \ then\ case\ x\ {\isasymtau}\ of\ {\isasymbottom}\ {\isasymRightarrow}\ invalid\ {\isasymtau}\ {\isacharbar}{\kern0pt}\ {\isasymlfloor}a{\isasymrfloor}\ {\isasymRightarrow}\ {\isasymlfloor}{\isasymlfloor}True{\isasymrfloor}{\isasymrfloor}%
\endisatagproof
\isanewline}%
\SNIP{interpretation:OclIsTypeOfCAD-Model-CAD-Model-12}{%
\isatagproof
\ \ \ \ \ \ \ \ \ \ else\ invalid\ {\isasymtau}{\isacharparenright}{\kern0pt}\ {\isacharequal}{\kern0pt}%
\endisatagproof
\isanewline}%
\SNIP{interpretation:OclIsTypeOfCAD-Model-CAD-Model-13}{%
\isatagproof
\ \ \ \ \ \ \ \ \ \ \ \ \ \ {\isacharparenleft}{\kern0pt}if\ {\isacharparenleft}{\kern0pt}{\isasymupsilon}\ x{\isacharparenright}{\kern0pt}\ {\isasymtau}\ {\isacharequal}{\kern0pt}\ {\isasymlfloor}{\isasymlfloor}True{\isasymrfloor}{\isasymrfloor}\ then\ {\isasymlfloor}{\isasymlfloor}True{\isasymrfloor}{\isasymrfloor}\ else\ invalid\ {\isasymtau}{\isacharparenright}{\kern0pt}{\isachardoublequoteclose}%
\endisatagproof
\isanewline}%
\SNIP{interpretation:OclIsTypeOfCAD-Model-CAD-Model-14}{%
\isatagproof
\ \ \ \ \isakeywordONE{by}\isamarkupfalse%
\ {\isacharparenleft}{\kern0pt}auto\ split{\isacharcolon}{\kern0pt}\ option{\isachardot}{\kern0pt}split{\isacharcomma}{\kern0pt}%
\endisatagproof
\isanewline}%
\SNIP{interpretation:OclIsTypeOfCAD-Model-CAD-Model-15}{%
\isatagproof
\ \ \ \ \ \ \ \ metis\ OclValid{\isacharunderscore}{\kern0pt}def\ bot{\isacharunderscore}{\kern0pt}option{\isacharunderscore}{\kern0pt}def\ foundation{\isadigit{1}}{\isadigit{8}}{\isacharprime}{\kern0pt}\ true{\isacharunderscore}{\kern0pt}def{\isacharparenright}{\kern0pt}%
\endisatagproof
\isanewline}%
\SNIP{interpretation:OclIsTypeOfCAD-Model-CAD-Model-16}{%
\isatagproof
\isakeywordONE{qed}\isamarkupfalse%
\endisatagproof
\isadelimproof
\endisadelimproof
}%
\SNIP{interpretation:OclIsTypeOfNamespace-Namespace-0}{%
\setisabellecontext{Brake{\isacharunderscore}{\kern0pt}System}%
\isakeywordONE{interpretation}\isamarkupfalse%
\ OclIsTypeOf\isactrlsub N\isactrlsub a\isactrlsub m\isactrlsub e\isactrlsub s\isactrlsub p\isactrlsub a\isactrlsub c\isactrlsub e{\isacharunderscore}{\kern0pt}Namespace{\isacharcolon}{\kern0pt}\isanewline}%
\SNIP{interpretation:OclIsTypeOfNamespace-Namespace-1}{%
\ \ \ \ profile{\isacharunderscore}{\kern0pt}mono{\isacharunderscore}{\kern0pt}schemeV\isanewline}%
\SNIP{interpretation:OclIsTypeOfNamespace-Namespace-2}{%
\ \ \ \ {\isachardoublequoteopen}OclIsTypeOf\isactrlsub N\isactrlsub a\isactrlsub m\isactrlsub e\isactrlsub s\isactrlsub p\isactrlsub a\isactrlsub c\isactrlsub e{\isacharcolon}{\kern0pt}{\isacharcolon}{\kern0pt}Namespace\ {\isasymRightarrow}\ Boolean{\isachardoublequoteclose}\isanewline}%
\SNIP{interpretation:OclIsTypeOfNamespace-Namespace-3}{%
\ \ \ \ {\isachardoublequoteopen}{\isasymlambda}\ {\isacharunderscore}{\kern0pt}{\isacharcolon}{\kern0pt}{\isacharcolon}{\kern0pt}{\isacharparenleft}{\kern0pt}{\isasymlangle}{\isasymlangle}{\isasymT}\isactrlsub N\isactrlsub a\isactrlsub m\isactrlsub e\isactrlsub s\isactrlsub p\isactrlsub a\isactrlsub c\isactrlsub e{\isasymrangle}\isactrlsub {\isasymbottom}{\isasymrangle}\isactrlsub {\isasymbottom}{\isacharparenright}{\kern0pt}{\isachardot}{\kern0pt}\ {\isasymlfloor}{\isasymlfloor}True{\isasymrfloor}{\isasymrfloor}{\isachardoublequoteclose}\isanewline}%
\SNIP{interpretation:OclIsTypeOfNamespace-Namespace-4}{%
\isadelimproof
\endisadelimproof
\isatagproof
\isakeywordONE{proof}\isamarkupfalse%
\ {\isacharparenleft}{\kern0pt}unfold{\isacharunderscore}{\kern0pt}locales{\isacharcomma}{\kern0pt}%
\endisatagproof
\isanewline}%
\SNIP{interpretation:OclIsTypeOfNamespace-Namespace-5}{%
\isatagproof
\ \ \ \ \ \ \ \ unfold\ OclIsTypeOf\isactrlsub N\isactrlsub a\isactrlsub m\isactrlsub e\isactrlsub s\isactrlsub p\isactrlsub a\isactrlsub c\isactrlsub e{\isacharunderscore}{\kern0pt}Namespace{\isacharprime}{\kern0pt}\ OclValid{\isacharunderscore}{\kern0pt}def\ true{\isacharunderscore}{\kern0pt}def{\isacharcomma}{\kern0pt}%
\endisatagproof
\isanewline}%
\SNIP{interpretation:OclIsTypeOfNamespace-Namespace-6}{%
\isatagproof
\ \ \ \ \ \ \ \ simp\ add{\isacharcolon}{\kern0pt}\ atomize{\isacharunderscore}{\kern0pt}eq{\isacharcomma}{\kern0pt}\ rule\ ext{\isacharparenright}{\kern0pt}%
\endisatagproof
\isanewline}%
\SNIP{interpretation:OclIsTypeOfNamespace-Namespace-7}{%
\isatagproof
\ \ \isakeywordTHREE{fix}\isamarkupfalse%
\endisatagproof
\isanewline}%
\SNIP{interpretation:OclIsTypeOfNamespace-Namespace-8}{%
\isatagproof
\ \ \ \ x\ {\isacharcolon}{\kern0pt}{\isacharcolon}{\kern0pt}\ {\isachardoublequoteopen}Namespace{\isachardoublequoteclose}\ \isakeywordTWO{and}%
\endisatagproof
\isanewline}%
\SNIP{interpretation:OclIsTypeOfNamespace-Namespace-9}{%
\isatagproof
\ \ \ \ {\isasymtau}\ {\isacharcolon}{\kern0pt}{\isacharcolon}{\kern0pt}\ {\isachardoublequoteopen}{\isasymAA}\ st{\isachardoublequoteclose}%
\endisatagproof
\isanewline}%
\SNIP{interpretation:OclIsTypeOfNamespace-Namespace-10}{%
\isatagproof
\ \ \isakeywordTHREE{show}\isamarkupfalse%
\ {\isachardoublequoteopen}{\isacharparenleft}{\kern0pt}if\ {\isacharparenleft}{\kern0pt}{\isasymupsilon}\ x{\isacharparenright}{\kern0pt}\ {\isasymtau}\ {\isacharequal}{\kern0pt}\ {\isasymlfloor}{\isasymlfloor}True{\isasymrfloor}{\isasymrfloor}%
\endisatagproof
\isanewline}%
\SNIP{interpretation:OclIsTypeOfNamespace-Namespace-11}{%
\isatagproof
\ \ \ \ \ \ \ \ \ \ then\ case\ x\ {\isasymtau}\ of\ {\isasymbottom}\ {\isasymRightarrow}\ invalid\ {\isasymtau}\ {\isacharbar}{\kern0pt}\ {\isasymlfloor}a{\isasymrfloor}\ {\isasymRightarrow}\ {\isasymlfloor}{\isasymlfloor}True{\isasymrfloor}{\isasymrfloor}%
\endisatagproof
\isanewline}%
\SNIP{interpretation:OclIsTypeOfNamespace-Namespace-12}{%
\isatagproof
\ \ \ \ \ \ \ \ \ \ else\ invalid\ {\isasymtau}{\isacharparenright}{\kern0pt}\ {\isacharequal}{\kern0pt}%
\endisatagproof
\isanewline}%
\SNIP{interpretation:OclIsTypeOfNamespace-Namespace-13}{%
\isatagproof
\ \ \ \ \ \ \ \ \ \ \ \ \ \ {\isacharparenleft}{\kern0pt}if\ {\isacharparenleft}{\kern0pt}{\isasymupsilon}\ x{\isacharparenright}{\kern0pt}\ {\isasymtau}\ {\isacharequal}{\kern0pt}\ {\isasymlfloor}{\isasymlfloor}True{\isasymrfloor}{\isasymrfloor}\ then\ {\isasymlfloor}{\isasymlfloor}True{\isasymrfloor}{\isasymrfloor}\ else\ invalid\ {\isasymtau}{\isacharparenright}{\kern0pt}{\isachardoublequoteclose}%
\endisatagproof
\isanewline}%
\SNIP{interpretation:OclIsTypeOfNamespace-Namespace-14}{%
\isatagproof
\ \ \ \ \isakeywordONE{by}\isamarkupfalse%
\ {\isacharparenleft}{\kern0pt}auto\ split{\isacharcolon}{\kern0pt}\ option{\isachardot}{\kern0pt}split{\isacharcomma}{\kern0pt}%
\endisatagproof
\isanewline}%
\SNIP{interpretation:OclIsTypeOfNamespace-Namespace-15}{%
\isatagproof
\ \ \ \ \ \ \ \ metis\ OclValid{\isacharunderscore}{\kern0pt}def\ bot{\isacharunderscore}{\kern0pt}option{\isacharunderscore}{\kern0pt}def\ foundation{\isadigit{1}}{\isadigit{8}}{\isacharprime}{\kern0pt}\ true{\isacharunderscore}{\kern0pt}def{\isacharparenright}{\kern0pt}%
\endisatagproof
\isanewline}%
\SNIP{interpretation:OclIsTypeOfNamespace-Namespace-16}{%
\isatagproof
\isakeywordONE{qed}\isamarkupfalse%
\endisatagproof
\isadelimproof
\endisadelimproof
}%
\SNIP{interpretation:OclIsTypeOfParameter-Parameter-0}{%
\setisabellecontext{Brake{\isacharunderscore}{\kern0pt}System}%
\isakeywordONE{interpretation}\isamarkupfalse%
\ OclIsTypeOf\isactrlsub P\isactrlsub a\isactrlsub r\isactrlsub a\isactrlsub m\isactrlsub e\isactrlsub t\isactrlsub e\isactrlsub r{\isacharunderscore}{\kern0pt}Parameter{\isacharcolon}{\kern0pt}\isanewline}%
\SNIP{interpretation:OclIsTypeOfParameter-Parameter-1}{%
\ \ \ \ profile{\isacharunderscore}{\kern0pt}mono{\isacharunderscore}{\kern0pt}schemeV\isanewline}%
\SNIP{interpretation:OclIsTypeOfParameter-Parameter-2}{%
\ \ \ \ {\isachardoublequoteopen}OclIsTypeOf\isactrlsub P\isactrlsub a\isactrlsub r\isactrlsub a\isactrlsub m\isactrlsub e\isactrlsub t\isactrlsub e\isactrlsub r{\isacharcolon}{\kern0pt}{\isacharcolon}{\kern0pt}Parameter\ {\isasymRightarrow}\ Boolean{\isachardoublequoteclose}\isanewline}%
\SNIP{interpretation:OclIsTypeOfParameter-Parameter-3}{%
\ \ \ \ {\isachardoublequoteopen}{\isasymlambda}\ {\isacharunderscore}{\kern0pt}{\isacharcolon}{\kern0pt}{\isacharcolon}{\kern0pt}{\isacharparenleft}{\kern0pt}{\isasymlangle}{\isasymlangle}{\isasymT}\isactrlsub P\isactrlsub a\isactrlsub r\isactrlsub a\isactrlsub m\isactrlsub e\isactrlsub t\isactrlsub e\isactrlsub r{\isasymrangle}\isactrlsub {\isasymbottom}{\isasymrangle}\isactrlsub {\isasymbottom}{\isacharparenright}{\kern0pt}{\isachardot}{\kern0pt}\ {\isasymlfloor}{\isasymlfloor}True{\isasymrfloor}{\isasymrfloor}{\isachardoublequoteclose}\isanewline}%
\SNIP{interpretation:OclIsTypeOfParameter-Parameter-4}{%
\isadelimproof
\endisadelimproof
\isatagproof
\isakeywordONE{proof}\isamarkupfalse%
\ {\isacharparenleft}{\kern0pt}unfold{\isacharunderscore}{\kern0pt}locales{\isacharcomma}{\kern0pt}%
\endisatagproof
\isanewline}%
\SNIP{interpretation:OclIsTypeOfParameter-Parameter-5}{%
\isatagproof
\ \ \ \ \ \ \ \ unfold\ OclIsTypeOf\isactrlsub P\isactrlsub a\isactrlsub r\isactrlsub a\isactrlsub m\isactrlsub e\isactrlsub t\isactrlsub e\isactrlsub r{\isacharunderscore}{\kern0pt}Parameter{\isacharprime}{\kern0pt}\ OclValid{\isacharunderscore}{\kern0pt}def\ true{\isacharunderscore}{\kern0pt}def{\isacharcomma}{\kern0pt}%
\endisatagproof
\isanewline}%
\SNIP{interpretation:OclIsTypeOfParameter-Parameter-6}{%
\isatagproof
\ \ \ \ \ \ \ \ simp\ add{\isacharcolon}{\kern0pt}\ atomize{\isacharunderscore}{\kern0pt}eq{\isacharcomma}{\kern0pt}\ rule\ ext{\isacharparenright}{\kern0pt}%
\endisatagproof
\isanewline}%
\SNIP{interpretation:OclIsTypeOfParameter-Parameter-7}{%
\isatagproof
\ \ \isakeywordTHREE{fix}\isamarkupfalse%
\endisatagproof
\isanewline}%
\SNIP{interpretation:OclIsTypeOfParameter-Parameter-8}{%
\isatagproof
\ \ \ \ x\ {\isacharcolon}{\kern0pt}{\isacharcolon}{\kern0pt}\ {\isachardoublequoteopen}Parameter{\isachardoublequoteclose}\ \isakeywordTWO{and}%
\endisatagproof
\isanewline}%
\SNIP{interpretation:OclIsTypeOfParameter-Parameter-9}{%
\isatagproof
\ \ \ \ {\isasymtau}\ {\isacharcolon}{\kern0pt}{\isacharcolon}{\kern0pt}\ {\isachardoublequoteopen}{\isasymAA}\ st{\isachardoublequoteclose}%
\endisatagproof
\isanewline}%
\SNIP{interpretation:OclIsTypeOfParameter-Parameter-10}{%
\isatagproof
\ \ \isakeywordTHREE{show}\isamarkupfalse%
\ {\isachardoublequoteopen}{\isacharparenleft}{\kern0pt}if\ {\isacharparenleft}{\kern0pt}{\isasymupsilon}\ x{\isacharparenright}{\kern0pt}\ {\isasymtau}\ {\isacharequal}{\kern0pt}\ {\isasymlfloor}{\isasymlfloor}True{\isasymrfloor}{\isasymrfloor}%
\endisatagproof
\isanewline}%
\SNIP{interpretation:OclIsTypeOfParameter-Parameter-11}{%
\isatagproof
\ \ \ \ \ \ \ \ \ \ then\ case\ x\ {\isasymtau}\ of\ {\isasymbottom}\ {\isasymRightarrow}\ invalid\ {\isasymtau}\ {\isacharbar}{\kern0pt}\ {\isasymlfloor}a{\isasymrfloor}\ {\isasymRightarrow}\ {\isasymlfloor}{\isasymlfloor}True{\isasymrfloor}{\isasymrfloor}%
\endisatagproof
\isanewline}%
\SNIP{interpretation:OclIsTypeOfParameter-Parameter-12}{%
\isatagproof
\ \ \ \ \ \ \ \ \ \ else\ invalid\ {\isasymtau}{\isacharparenright}{\kern0pt}\ {\isacharequal}{\kern0pt}%
\endisatagproof
\isanewline}%
\SNIP{interpretation:OclIsTypeOfParameter-Parameter-13}{%
\isatagproof
\ \ \ \ \ \ \ \ \ \ \ \ \ \ {\isacharparenleft}{\kern0pt}if\ {\isacharparenleft}{\kern0pt}{\isasymupsilon}\ x{\isacharparenright}{\kern0pt}\ {\isasymtau}\ {\isacharequal}{\kern0pt}\ {\isasymlfloor}{\isasymlfloor}True{\isasymrfloor}{\isasymrfloor}\ then\ {\isasymlfloor}{\isasymlfloor}True{\isasymrfloor}{\isasymrfloor}\ else\ invalid\ {\isasymtau}{\isacharparenright}{\kern0pt}{\isachardoublequoteclose}%
\endisatagproof
\isanewline}%
\SNIP{interpretation:OclIsTypeOfParameter-Parameter-14}{%
\isatagproof
\ \ \ \ \isakeywordONE{by}\isamarkupfalse%
\ {\isacharparenleft}{\kern0pt}auto\ split{\isacharcolon}{\kern0pt}\ option{\isachardot}{\kern0pt}split{\isacharcomma}{\kern0pt}%
\endisatagproof
\isanewline}%
\SNIP{interpretation:OclIsTypeOfParameter-Parameter-15}{%
\isatagproof
\ \ \ \ \ \ \ \ metis\ OclValid{\isacharunderscore}{\kern0pt}def\ bot{\isacharunderscore}{\kern0pt}option{\isacharunderscore}{\kern0pt}def\ foundation{\isadigit{1}}{\isadigit{8}}{\isacharprime}{\kern0pt}\ true{\isacharunderscore}{\kern0pt}def{\isacharparenright}{\kern0pt}%
\endisatagproof
\isanewline}%
\SNIP{interpretation:OclIsTypeOfParameter-Parameter-16}{%
\isatagproof
\isakeywordONE{qed}\isamarkupfalse%
\endisatagproof
\isadelimproof
\endisadelimproof
}%
\SNIP{interpretation:OclIsTypeOfNumericParameter-NumericParameter-0}{%
\setisabellecontext{Brake{\isacharunderscore}{\kern0pt}System}%
\isakeywordONE{interpretation}\isamarkupfalse%
\ OclIsTypeOf\isactrlsub N\isactrlsub u\isactrlsub m\isactrlsub e\isactrlsub r\isactrlsub i\isactrlsub c\isactrlsub P\isactrlsub a\isactrlsub r\isactrlsub a\isactrlsub m\isactrlsub e\isactrlsub t\isactrlsub e\isactrlsub r{\isacharunderscore}{\kern0pt}NumericParameter{\isacharcolon}{\kern0pt}\isanewline}%
\SNIP{interpretation:OclIsTypeOfNumericParameter-NumericParameter-1}{%
\ \ \ \ profile{\isacharunderscore}{\kern0pt}mono{\isacharunderscore}{\kern0pt}schemeV\isanewline}%
\SNIP{interpretation:OclIsTypeOfNumericParameter-NumericParameter-2}{%
\ \ \ \ {\isachardoublequoteopen}OclIsTypeOf\isactrlsub N\isactrlsub u\isactrlsub m\isactrlsub e\isactrlsub r\isactrlsub i\isactrlsub c\isactrlsub P\isactrlsub a\isactrlsub r\isactrlsub a\isactrlsub m\isactrlsub e\isactrlsub t\isactrlsub e\isactrlsub r{\isacharcolon}{\kern0pt}{\isacharcolon}{\kern0pt}NumericParameter\ {\isasymRightarrow}\ Boolean{\isachardoublequoteclose}\isanewline}%
\SNIP{interpretation:OclIsTypeOfNumericParameter-NumericParameter-3}{%
\ \ \ \ {\isachardoublequoteopen}{\isasymlambda}\ {\isacharunderscore}{\kern0pt}{\isacharcolon}{\kern0pt}{\isacharcolon}{\kern0pt}{\isacharparenleft}{\kern0pt}{\isasymlangle}{\isasymlangle}{\isasymT}\isactrlsub N\isactrlsub u\isactrlsub m\isactrlsub e\isactrlsub r\isactrlsub i\isactrlsub c\isactrlsub P\isactrlsub a\isactrlsub r\isactrlsub a\isactrlsub m\isactrlsub e\isactrlsub t\isactrlsub e\isactrlsub r{\isasymrangle}\isactrlsub {\isasymbottom}{\isasymrangle}\isactrlsub {\isasymbottom}{\isacharparenright}{\kern0pt}{\isachardot}{\kern0pt}\ {\isasymlfloor}{\isasymlfloor}True{\isasymrfloor}{\isasymrfloor}{\isachardoublequoteclose}\isanewline}%
\SNIP{interpretation:OclIsTypeOfNumericParameter-NumericParameter-4}{%
\isadelimproof
\endisadelimproof
\isatagproof
\isakeywordONE{proof}\isamarkupfalse%
\ {\isacharparenleft}{\kern0pt}unfold{\isacharunderscore}{\kern0pt}locales{\isacharcomma}{\kern0pt}%
\endisatagproof
\isanewline}%
\SNIP{interpretation:OclIsTypeOfNumericParameter-NumericParameter-5}{%
\isatagproof
\ \ \ \ \ \ \ \ unfold\ OclIsTypeOf\isactrlsub N\isactrlsub u\isactrlsub m\isactrlsub e\isactrlsub r\isactrlsub i\isactrlsub c\isactrlsub P\isactrlsub a\isactrlsub r\isactrlsub a\isactrlsub m\isactrlsub e\isactrlsub t\isactrlsub e\isactrlsub r{\isacharunderscore}{\kern0pt}NumericParameter{\isacharprime}{\kern0pt}%
\endisatagproof
\isanewline}%
\SNIP{interpretation:OclIsTypeOfNumericParameter-NumericParameter-6}{%
\isatagproof
\ \ \ \ \ \ \ \ \ \ \ \ \ \ \ \ OclValid{\isacharunderscore}{\kern0pt}def\ true{\isacharunderscore}{\kern0pt}def{\isacharcomma}{\kern0pt}\ simp\ add{\isacharcolon}{\kern0pt}\ atomize{\isacharunderscore}{\kern0pt}eq{\isacharcomma}{\kern0pt}\ rule\ ext{\isacharparenright}{\kern0pt}%
\endisatagproof
\isanewline}%
\SNIP{interpretation:OclIsTypeOfNumericParameter-NumericParameter-7}{%
\isatagproof
\ \ \isakeywordTHREE{fix}\isamarkupfalse%
\endisatagproof
\isanewline}%
\SNIP{interpretation:OclIsTypeOfNumericParameter-NumericParameter-8}{%
\isatagproof
\ \ \ \ x\ {\isacharcolon}{\kern0pt}{\isacharcolon}{\kern0pt}\ {\isachardoublequoteopen}NumericParameter{\isachardoublequoteclose}\ \isakeywordTWO{and}%
\endisatagproof
\isanewline}%
\SNIP{interpretation:OclIsTypeOfNumericParameter-NumericParameter-9}{%
\isatagproof
\ \ \ \ {\isasymtau}\ {\isacharcolon}{\kern0pt}{\isacharcolon}{\kern0pt}\ {\isachardoublequoteopen}{\isasymAA}\ st{\isachardoublequoteclose}%
\endisatagproof
\isanewline}%
\SNIP{interpretation:OclIsTypeOfNumericParameter-NumericParameter-10}{%
\isatagproof
\ \ \isakeywordTHREE{show}\isamarkupfalse%
\ {\isachardoublequoteopen}{\isacharparenleft}{\kern0pt}if\ {\isacharparenleft}{\kern0pt}{\isasymupsilon}\ x{\isacharparenright}{\kern0pt}\ {\isasymtau}\ {\isacharequal}{\kern0pt}\ {\isasymlfloor}{\isasymlfloor}True{\isasymrfloor}{\isasymrfloor}%
\endisatagproof
\isanewline}%
\SNIP{interpretation:OclIsTypeOfNumericParameter-NumericParameter-11}{%
\isatagproof
\ \ \ \ \ \ \ \ \ \ then\ case\ x\ {\isasymtau}\ of\ {\isasymbottom}\ {\isasymRightarrow}\ invalid\ {\isasymtau}\ {\isacharbar}{\kern0pt}\ {\isasymlfloor}a{\isasymrfloor}\ {\isasymRightarrow}\ {\isasymlfloor}{\isasymlfloor}True{\isasymrfloor}{\isasymrfloor}%
\endisatagproof
\isanewline}%
\SNIP{interpretation:OclIsTypeOfNumericParameter-NumericParameter-12}{%
\isatagproof
\ \ \ \ \ \ \ \ \ \ else\ invalid\ {\isasymtau}{\isacharparenright}{\kern0pt}\ {\isacharequal}{\kern0pt}%
\endisatagproof
\isanewline}%
\SNIP{interpretation:OclIsTypeOfNumericParameter-NumericParameter-13}{%
\isatagproof
\ \ \ \ \ \ \ \ \ \ \ \ \ \ {\isacharparenleft}{\kern0pt}if\ {\isacharparenleft}{\kern0pt}{\isasymupsilon}\ x{\isacharparenright}{\kern0pt}\ {\isasymtau}\ {\isacharequal}{\kern0pt}\ {\isasymlfloor}{\isasymlfloor}True{\isasymrfloor}{\isasymrfloor}\ then\ {\isasymlfloor}{\isasymlfloor}True{\isasymrfloor}{\isasymrfloor}\ else\ invalid\ {\isasymtau}{\isacharparenright}{\kern0pt}{\isachardoublequoteclose}%
\endisatagproof
\isanewline}%
\SNIP{interpretation:OclIsTypeOfNumericParameter-NumericParameter-14}{%
\isatagproof
\ \ \ \ \isakeywordONE{by}\isamarkupfalse%
\ {\isacharparenleft}{\kern0pt}auto\ split{\isacharcolon}{\kern0pt}\ option{\isachardot}{\kern0pt}split{\isacharcomma}{\kern0pt}%
\endisatagproof
\isanewline}%
\SNIP{interpretation:OclIsTypeOfNumericParameter-NumericParameter-15}{%
\isatagproof
\ \ \ \ \ \ \ \ metis\ OclValid{\isacharunderscore}{\kern0pt}def\ bot{\isacharunderscore}{\kern0pt}option{\isacharunderscore}{\kern0pt}def\ foundation{\isadigit{1}}{\isadigit{8}}{\isacharprime}{\kern0pt}\ true{\isacharunderscore}{\kern0pt}def{\isacharparenright}{\kern0pt}%
\endisatagproof
\isanewline}%
\SNIP{interpretation:OclIsTypeOfNumericParameter-NumericParameter-16}{%
\isatagproof
\isakeywordONE{qed}\isamarkupfalse%
\endisatagproof
\isadelimproof
\endisadelimproof
}%
\SNIP{interpretation:OclIsTypeOfStringParameter-StringParameter-0}{%
\setisabellecontext{Brake{\isacharunderscore}{\kern0pt}System}%
\isakeywordONE{interpretation}\isamarkupfalse%
\ OclIsTypeOf\isactrlsub S\isactrlsub t\isactrlsub r\isactrlsub i\isactrlsub n\isactrlsub g\isactrlsub P\isactrlsub a\isactrlsub r\isactrlsub a\isactrlsub m\isactrlsub e\isactrlsub t\isactrlsub e\isactrlsub r{\isacharunderscore}{\kern0pt}StringParameter{\isacharcolon}{\kern0pt}\isanewline}%
\SNIP{interpretation:OclIsTypeOfStringParameter-StringParameter-1}{%
\ \ \ \ profile{\isacharunderscore}{\kern0pt}mono{\isacharunderscore}{\kern0pt}schemeV\isanewline}%
\SNIP{interpretation:OclIsTypeOfStringParameter-StringParameter-2}{%
\ \ \ \ {\isachardoublequoteopen}OclIsTypeOf\isactrlsub S\isactrlsub t\isactrlsub r\isactrlsub i\isactrlsub n\isactrlsub g\isactrlsub P\isactrlsub a\isactrlsub r\isactrlsub a\isactrlsub m\isactrlsub e\isactrlsub t\isactrlsub e\isactrlsub r{\isacharcolon}{\kern0pt}{\isacharcolon}{\kern0pt}StringParameter\ {\isasymRightarrow}\ Boolean{\isachardoublequoteclose}\isanewline}%
\SNIP{interpretation:OclIsTypeOfStringParameter-StringParameter-3}{%
\ \ \ \ {\isachardoublequoteopen}{\isasymlambda}\ {\isacharunderscore}{\kern0pt}{\isacharcolon}{\kern0pt}{\isacharcolon}{\kern0pt}{\isacharparenleft}{\kern0pt}{\isasymlangle}{\isasymlangle}{\isasymT}\isactrlsub S\isactrlsub t\isactrlsub r\isactrlsub i\isactrlsub n\isactrlsub g\isactrlsub P\isactrlsub a\isactrlsub r\isactrlsub a\isactrlsub m\isactrlsub e\isactrlsub t\isactrlsub e\isactrlsub r{\isasymrangle}\isactrlsub {\isasymbottom}{\isasymrangle}\isactrlsub {\isasymbottom}{\isacharparenright}{\kern0pt}{\isachardot}{\kern0pt}\ {\isasymlfloor}{\isasymlfloor}True{\isasymrfloor}{\isasymrfloor}{\isachardoublequoteclose}\isanewline}%
\SNIP{interpretation:OclIsTypeOfStringParameter-StringParameter-4}{%
\isadelimproof
\endisadelimproof
\isatagproof
\isakeywordONE{proof}\isamarkupfalse%
\ {\isacharparenleft}{\kern0pt}unfold{\isacharunderscore}{\kern0pt}locales{\isacharcomma}{\kern0pt}%
\endisatagproof
\isanewline}%
\SNIP{interpretation:OclIsTypeOfStringParameter-StringParameter-5}{%
\isatagproof
\ \ \ \ \ \ \ \ unfold\ OclIsTypeOf\isactrlsub S\isactrlsub t\isactrlsub r\isactrlsub i\isactrlsub n\isactrlsub g\isactrlsub P\isactrlsub a\isactrlsub r\isactrlsub a\isactrlsub m\isactrlsub e\isactrlsub t\isactrlsub e\isactrlsub r{\isacharunderscore}{\kern0pt}StringParameter{\isacharprime}{\kern0pt}\ OclValid{\isacharunderscore}{\kern0pt}def\ true{\isacharunderscore}{\kern0pt}def{\isacharcomma}{\kern0pt}%
\endisatagproof
\isanewline}%
\SNIP{interpretation:OclIsTypeOfStringParameter-StringParameter-6}{%
\isatagproof
\ \ \ \ \ \ \ \ simp\ add{\isacharcolon}{\kern0pt}\ atomize{\isacharunderscore}{\kern0pt}eq{\isacharcomma}{\kern0pt}\ rule\ ext{\isacharparenright}{\kern0pt}%
\endisatagproof
\isanewline}%
\SNIP{interpretation:OclIsTypeOfStringParameter-StringParameter-7}{%
\isatagproof
\ \ \isakeywordTHREE{fix}\isamarkupfalse%
\endisatagproof
\isanewline}%
\SNIP{interpretation:OclIsTypeOfStringParameter-StringParameter-8}{%
\isatagproof
\ \ \ \ x\ {\isacharcolon}{\kern0pt}{\isacharcolon}{\kern0pt}\ {\isachardoublequoteopen}StringParameter{\isachardoublequoteclose}\ \isakeywordTWO{and}%
\endisatagproof
\isanewline}%
\SNIP{interpretation:OclIsTypeOfStringParameter-StringParameter-9}{%
\isatagproof
\ \ \ \ {\isasymtau}\ {\isacharcolon}{\kern0pt}{\isacharcolon}{\kern0pt}\ {\isachardoublequoteopen}{\isasymAA}\ st{\isachardoublequoteclose}%
\endisatagproof
\isanewline}%
\SNIP{interpretation:OclIsTypeOfStringParameter-StringParameter-10}{%
\isatagproof
\ \ \isakeywordTHREE{show}\isamarkupfalse%
\ {\isachardoublequoteopen}{\isacharparenleft}{\kern0pt}if\ {\isacharparenleft}{\kern0pt}{\isasymupsilon}\ x{\isacharparenright}{\kern0pt}\ {\isasymtau}\ {\isacharequal}{\kern0pt}\ {\isasymlfloor}{\isasymlfloor}True{\isasymrfloor}{\isasymrfloor}%
\endisatagproof
\isanewline}%
\SNIP{interpretation:OclIsTypeOfStringParameter-StringParameter-11}{%
\isatagproof
\ \ \ \ \ \ \ \ \ \ then\ case\ x\ {\isasymtau}\ of\ {\isasymbottom}\ {\isasymRightarrow}\ invalid\ {\isasymtau}\ {\isacharbar}{\kern0pt}\ {\isasymlfloor}a{\isasymrfloor}\ {\isasymRightarrow}\ {\isasymlfloor}{\isasymlfloor}True{\isasymrfloor}{\isasymrfloor}%
\endisatagproof
\isanewline}%
\SNIP{interpretation:OclIsTypeOfStringParameter-StringParameter-12}{%
\isatagproof
\ \ \ \ \ \ \ \ \ \ else\ invalid\ {\isasymtau}{\isacharparenright}{\kern0pt}\ {\isacharequal}{\kern0pt}%
\endisatagproof
\isanewline}%
\SNIP{interpretation:OclIsTypeOfStringParameter-StringParameter-13}{%
\isatagproof
\ \ \ \ \ \ \ \ \ \ \ \ \ \ {\isacharparenleft}{\kern0pt}if\ {\isacharparenleft}{\kern0pt}{\isasymupsilon}\ x{\isacharparenright}{\kern0pt}\ {\isasymtau}\ {\isacharequal}{\kern0pt}\ {\isasymlfloor}{\isasymlfloor}True{\isasymrfloor}{\isasymrfloor}\ then\ {\isasymlfloor}{\isasymlfloor}True{\isasymrfloor}{\isasymrfloor}\ else\ invalid\ {\isasymtau}{\isacharparenright}{\kern0pt}{\isachardoublequoteclose}%
\endisatagproof
\isanewline}%
\SNIP{interpretation:OclIsTypeOfStringParameter-StringParameter-14}{%
\isatagproof
\ \ \ \ \isakeywordONE{by}\isamarkupfalse%
\ {\isacharparenleft}{\kern0pt}auto\ split{\isacharcolon}{\kern0pt}\ option{\isachardot}{\kern0pt}split{\isacharcomma}{\kern0pt}%
\endisatagproof
\isanewline}%
\SNIP{interpretation:OclIsTypeOfStringParameter-StringParameter-15}{%
\isatagproof
\ \ \ \ \ \ \ \ metis\ OclValid{\isacharunderscore}{\kern0pt}def\ bot{\isacharunderscore}{\kern0pt}option{\isacharunderscore}{\kern0pt}def\ foundation{\isadigit{1}}{\isadigit{8}}{\isacharprime}{\kern0pt}\ true{\isacharunderscore}{\kern0pt}def{\isacharparenright}{\kern0pt}%
\endisatagproof
\isanewline}%
\SNIP{interpretation:OclIsTypeOfStringParameter-StringParameter-16}{%
\isatagproof
\isakeywordONE{qed}\isamarkupfalse%
\endisatagproof
\isadelimproof
\endisadelimproof
}%
\SNIP{interpretation:OclIsTypeOfBooleanParameter-BooleanParameter-0}{%
\setisabellecontext{Brake{\isacharunderscore}{\kern0pt}System}%
\isakeywordONE{interpretation}\isamarkupfalse%
\ OclIsTypeOf\isactrlsub B\isactrlsub o\isactrlsub o\isactrlsub l\isactrlsub e\isactrlsub a\isactrlsub n\isactrlsub P\isactrlsub a\isactrlsub r\isactrlsub a\isactrlsub m\isactrlsub e\isactrlsub t\isactrlsub e\isactrlsub r{\isacharunderscore}{\kern0pt}BooleanParameter{\isacharcolon}{\kern0pt}\isanewline}%
\SNIP{interpretation:OclIsTypeOfBooleanParameter-BooleanParameter-1}{%
\ \ \ \ profile{\isacharunderscore}{\kern0pt}mono{\isacharunderscore}{\kern0pt}schemeV\isanewline}%
\SNIP{interpretation:OclIsTypeOfBooleanParameter-BooleanParameter-2}{%
\ \ \ \ {\isachardoublequoteopen}OclIsTypeOf\isactrlsub B\isactrlsub o\isactrlsub o\isactrlsub l\isactrlsub e\isactrlsub a\isactrlsub n\isactrlsub P\isactrlsub a\isactrlsub r\isactrlsub a\isactrlsub m\isactrlsub e\isactrlsub t\isactrlsub e\isactrlsub r{\isacharcolon}{\kern0pt}{\isacharcolon}{\kern0pt}BooleanParameter\ {\isasymRightarrow}\ Boolean{\isachardoublequoteclose}\isanewline}%
\SNIP{interpretation:OclIsTypeOfBooleanParameter-BooleanParameter-3}{%
\ \ \ \ {\isachardoublequoteopen}{\isasymlambda}\ {\isacharunderscore}{\kern0pt}{\isacharcolon}{\kern0pt}{\isacharcolon}{\kern0pt}{\isacharparenleft}{\kern0pt}{\isasymlangle}{\isasymlangle}{\isasymT}\isactrlsub B\isactrlsub o\isactrlsub o\isactrlsub l\isactrlsub e\isactrlsub a\isactrlsub n\isactrlsub P\isactrlsub a\isactrlsub r\isactrlsub a\isactrlsub m\isactrlsub e\isactrlsub t\isactrlsub e\isactrlsub r{\isasymrangle}\isactrlsub {\isasymbottom}{\isasymrangle}\isactrlsub {\isasymbottom}{\isacharparenright}{\kern0pt}{\isachardot}{\kern0pt}\ {\isasymlfloor}{\isasymlfloor}True{\isasymrfloor}{\isasymrfloor}{\isachardoublequoteclose}\isanewline}%
\SNIP{interpretation:OclIsTypeOfBooleanParameter-BooleanParameter-4}{%
\isadelimproof
\endisadelimproof
\isatagproof
\isakeywordONE{proof}\isamarkupfalse%
\ {\isacharparenleft}{\kern0pt}unfold{\isacharunderscore}{\kern0pt}locales{\isacharcomma}{\kern0pt}%
\endisatagproof
\isanewline}%
\SNIP{interpretation:OclIsTypeOfBooleanParameter-BooleanParameter-5}{%
\isatagproof
\ \ \ \ \ \ \ \ unfold\ OclIsTypeOf\isactrlsub B\isactrlsub o\isactrlsub o\isactrlsub l\isactrlsub e\isactrlsub a\isactrlsub n\isactrlsub P\isactrlsub a\isactrlsub r\isactrlsub a\isactrlsub m\isactrlsub e\isactrlsub t\isactrlsub e\isactrlsub r{\isacharunderscore}{\kern0pt}BooleanParameter{\isacharprime}{\kern0pt}\ OclValid{\isacharunderscore}{\kern0pt}def\ true{\isacharunderscore}{\kern0pt}def{\isacharcomma}{\kern0pt}%
\endisatagproof
\isanewline}%
\SNIP{interpretation:OclIsTypeOfBooleanParameter-BooleanParameter-6}{%
\isatagproof
\ \ \ \ \ \ \ \ simp\ add{\isacharcolon}{\kern0pt}\ atomize{\isacharunderscore}{\kern0pt}eq{\isacharcomma}{\kern0pt}\ rule\ ext{\isacharparenright}{\kern0pt}%
\endisatagproof
\isanewline}%
\SNIP{interpretation:OclIsTypeOfBooleanParameter-BooleanParameter-7}{%
\isatagproof
\ \ \isakeywordTHREE{fix}\isamarkupfalse%
\endisatagproof
\isanewline}%
\SNIP{interpretation:OclIsTypeOfBooleanParameter-BooleanParameter-8}{%
\isatagproof
\ \ \ \ x\ {\isacharcolon}{\kern0pt}{\isacharcolon}{\kern0pt}\ {\isachardoublequoteopen}BooleanParameter{\isachardoublequoteclose}\ \isakeywordTWO{and}%
\endisatagproof
\isanewline}%
\SNIP{interpretation:OclIsTypeOfBooleanParameter-BooleanParameter-9}{%
\isatagproof
\ \ \ \ {\isasymtau}\ {\isacharcolon}{\kern0pt}{\isacharcolon}{\kern0pt}\ {\isachardoublequoteopen}{\isasymAA}\ st{\isachardoublequoteclose}%
\endisatagproof
\isanewline}%
\SNIP{interpretation:OclIsTypeOfBooleanParameter-BooleanParameter-10}{%
\isatagproof
\ \ \isakeywordTHREE{show}\isamarkupfalse%
\ {\isachardoublequoteopen}{\isacharparenleft}{\kern0pt}if\ {\isacharparenleft}{\kern0pt}{\isasymupsilon}\ x{\isacharparenright}{\kern0pt}\ {\isasymtau}\ {\isacharequal}{\kern0pt}\ {\isasymlfloor}{\isasymlfloor}True{\isasymrfloor}{\isasymrfloor}%
\endisatagproof
\isanewline}%
\SNIP{interpretation:OclIsTypeOfBooleanParameter-BooleanParameter-11}{%
\isatagproof
\ \ \ \ \ \ \ \ \ \ then\ case\ x\ {\isasymtau}\ of\ {\isasymbottom}\ {\isasymRightarrow}\ invalid\ {\isasymtau}\ {\isacharbar}{\kern0pt}\ {\isasymlfloor}a{\isasymrfloor}\ {\isasymRightarrow}\ {\isasymlfloor}{\isasymlfloor}True{\isasymrfloor}{\isasymrfloor}%
\endisatagproof
\isanewline}%
\SNIP{interpretation:OclIsTypeOfBooleanParameter-BooleanParameter-12}{%
\isatagproof
\ \ \ \ \ \ \ \ \ \ else\ invalid\ {\isasymtau}{\isacharparenright}{\kern0pt}\ {\isacharequal}{\kern0pt}%
\endisatagproof
\isanewline}%
\SNIP{interpretation:OclIsTypeOfBooleanParameter-BooleanParameter-13}{%
\isatagproof
\ \ \ \ \ \ \ \ \ \ \ \ \ \ {\isacharparenleft}{\kern0pt}if\ {\isacharparenleft}{\kern0pt}{\isasymupsilon}\ x{\isacharparenright}{\kern0pt}\ {\isasymtau}\ {\isacharequal}{\kern0pt}\ {\isasymlfloor}{\isasymlfloor}True{\isasymrfloor}{\isasymrfloor}\ then\ {\isasymlfloor}{\isasymlfloor}True{\isasymrfloor}{\isasymrfloor}\ else\ invalid\ {\isasymtau}{\isacharparenright}{\kern0pt}{\isachardoublequoteclose}%
\endisatagproof
\isanewline}%
\SNIP{interpretation:OclIsTypeOfBooleanParameter-BooleanParameter-14}{%
\isatagproof
\ \ \ \ \isakeywordONE{by}\isamarkupfalse%
\ {\isacharparenleft}{\kern0pt}auto\ split{\isacharcolon}{\kern0pt}\ option{\isachardot}{\kern0pt}split{\isacharcomma}{\kern0pt}%
\endisatagproof
\isanewline}%
\SNIP{interpretation:OclIsTypeOfBooleanParameter-BooleanParameter-15}{%
\isatagproof
\ \ \ \ \ \ \ \ metis\ OclValid{\isacharunderscore}{\kern0pt}def\ bot{\isacharunderscore}{\kern0pt}option{\isacharunderscore}{\kern0pt}def\ foundation{\isadigit{1}}{\isadigit{8}}{\isacharprime}{\kern0pt}\ true{\isacharunderscore}{\kern0pt}def{\isacharparenright}{\kern0pt}%
\endisatagproof
\isanewline}%
\SNIP{interpretation:OclIsTypeOfBooleanParameter-BooleanParameter-16}{%
\isatagproof
\isakeywordONE{qed}\isamarkupfalse%
\endisatagproof
\isadelimproof
\endisadelimproof
}%
\SNIP{subsubsection:dc8f54-0}{%
\setisabellecontext{Brake{\isacharunderscore}{\kern0pt}System}%
\isadelimdocument
\endisadelimdocument
\isatagdocument
Execution with Invalid or Null as Argument\isamarkuptrue%
\endisatagdocument
\isadelimdocument
\endisadelimdocument
}%
\SNIP{lemma:OclIsTypeOfBrakeSystem-BrakeSystem-strict2-0}{%
\setisabellecontext{Brake{\isacharunderscore}{\kern0pt}System}%
\isakeywordONE{lemma}\isamarkupfalse%
\ OclIsTypeOf\isactrlsub B\isactrlsub r\isactrlsub a\isactrlsub k\isactrlsub e\isactrlsub S\isactrlsub y\isactrlsub s\isactrlsub t\isactrlsub e\isactrlsub m{\isacharunderscore}{\kern0pt}BrakeSystem{\isacharunderscore}{\kern0pt}strict{\isadigit{2}}{\isacharbrackleft}{\kern0pt}simp{\isacharbrackright}{\kern0pt}{\isacharcolon}{\kern0pt}\isanewline}%
\SNIP{lemma:OclIsTypeOfBrakeSystem-BrakeSystem-strict2-1}{%
\ \ {\isachardoublequoteopen}{\isacharparenleft}{\kern0pt}null{\isacharcolon}{\kern0pt}{\isacharcolon}{\kern0pt}BrakeSystem{\isacharparenright}{\kern0pt}\ {\isachardot}{\kern0pt}oclIsTypeOf{\isacharparenleft}{\kern0pt}BrakeSystem{\isacharparenright}{\kern0pt}\ {\isacharequal}{\kern0pt}\ true{\isachardoublequoteclose}\isadelimproof
\endisadelimproof
\isanewline}%
\SNIP{lemma:OclIsTypeOfBrakeSystem-BrakeSystem-strict2-2}{%
\isadelimproof
\ \ \endisadelimproof
\isatagproof
\isakeywordONE{unfolding}\isamarkupfalse%
\ OclIsTypeOf\isactrlsub B\isactrlsub r\isactrlsub a\isactrlsub k\isactrlsub e\isactrlsub S\isactrlsub y\isactrlsub s\isactrlsub t\isactrlsub e\isactrlsub m{\isacharunderscore}{\kern0pt}BrakeSystem\ null{\isacharunderscore}{\kern0pt}fun{\isacharunderscore}{\kern0pt}def\ null{\isacharunderscore}{\kern0pt}option{\isacharunderscore}{\kern0pt}def%
\endisatagproof
\isanewline}%
\SNIP{lemma:OclIsTypeOfBrakeSystem-BrakeSystem-strict2-3}{%
\isatagproof
\ \ \isakeywordONE{by}\isamarkupfalse%
\ simp\endisatagproof
\isadelimproof
\endisadelimproof
}%
\SNIP{lemma:OclIsTypeOfBrakeComponent-BrakeComponent-strict2-0}{%
\setisabellecontext{Brake{\isacharunderscore}{\kern0pt}System}%
\isakeywordONE{lemma}\isamarkupfalse%
\ OclIsTypeOf\isactrlsub B\isactrlsub r\isactrlsub a\isactrlsub k\isactrlsub e\isactrlsub C\isactrlsub o\isactrlsub m\isactrlsub p\isactrlsub o\isactrlsub n\isactrlsub e\isactrlsub n\isactrlsub t{\isacharunderscore}{\kern0pt}BrakeComponent{\isacharunderscore}{\kern0pt}strict{\isadigit{2}}{\isacharbrackleft}{\kern0pt}simp{\isacharbrackright}{\kern0pt}{\isacharcolon}{\kern0pt}\isanewline}%
\SNIP{lemma:OclIsTypeOfBrakeComponent-BrakeComponent-strict2-1}{%
\ \ {\isachardoublequoteopen}{\isacharparenleft}{\kern0pt}null{\isacharcolon}{\kern0pt}{\isacharcolon}{\kern0pt}BrakeComponent{\isacharparenright}{\kern0pt}\ {\isachardot}{\kern0pt}oclIsTypeOf{\isacharparenleft}{\kern0pt}BrakeComponent{\isacharparenright}{\kern0pt}\ {\isacharequal}{\kern0pt}\ true{\isachardoublequoteclose}\isadelimproof
\endisadelimproof
\isanewline}%
\SNIP{lemma:OclIsTypeOfBrakeComponent-BrakeComponent-strict2-2}{%
\isadelimproof
\ \ \endisadelimproof
\isatagproof
\isakeywordONE{unfolding}\isamarkupfalse%
\ OclIsTypeOf\isactrlsub B\isactrlsub r\isactrlsub a\isactrlsub k\isactrlsub e\isactrlsub C\isactrlsub o\isactrlsub m\isactrlsub p\isactrlsub o\isactrlsub n\isactrlsub e\isactrlsub n\isactrlsub t{\isacharunderscore}{\kern0pt}BrakeComponent\ null{\isacharunderscore}{\kern0pt}fun{\isacharunderscore}{\kern0pt}def\ null{\isacharunderscore}{\kern0pt}option{\isacharunderscore}{\kern0pt}def%
\endisatagproof
\isanewline}%
\SNIP{lemma:OclIsTypeOfBrakeComponent-BrakeComponent-strict2-3}{%
\isatagproof
\ \ \isakeywordONE{by}\isamarkupfalse%
\ simp\endisatagproof
\isadelimproof
\endisadelimproof
}%
\SNIP{lemma:OclIsTypeOfABSSensor-ABSSensor-strict2-0}{%
\setisabellecontext{Brake{\isacharunderscore}{\kern0pt}System}%
\isakeywordONE{lemma}\isamarkupfalse%
\ OclIsTypeOf\isactrlsub A\isactrlsub B\isactrlsub S\isactrlsub S\isactrlsub e\isactrlsub n\isactrlsub s\isactrlsub o\isactrlsub r{\isacharunderscore}{\kern0pt}ABSSensor{\isacharunderscore}{\kern0pt}strict{\isadigit{2}}{\isacharbrackleft}{\kern0pt}simp{\isacharbrackright}{\kern0pt}{\isacharcolon}{\kern0pt}\isanewline}%
\SNIP{lemma:OclIsTypeOfABSSensor-ABSSensor-strict2-1}{%
\ \ {\isachardoublequoteopen}{\isacharparenleft}{\kern0pt}null{\isacharcolon}{\kern0pt}{\isacharcolon}{\kern0pt}ABSSensor{\isacharparenright}{\kern0pt}\ {\isachardot}{\kern0pt}oclIsTypeOf{\isacharparenleft}{\kern0pt}ABSSensor{\isacharparenright}{\kern0pt}\ {\isacharequal}{\kern0pt}\ true{\isachardoublequoteclose}\isadelimproof
\endisadelimproof
\isanewline}%
\SNIP{lemma:OclIsTypeOfABSSensor-ABSSensor-strict2-2}{%
\isadelimproof
\ \ \endisadelimproof
\isatagproof
\isakeywordONE{unfolding}\isamarkupfalse%
\ OclIsTypeOf\isactrlsub A\isactrlsub B\isactrlsub S\isactrlsub S\isactrlsub e\isactrlsub n\isactrlsub s\isactrlsub o\isactrlsub r{\isacharunderscore}{\kern0pt}ABSSensor\ null{\isacharunderscore}{\kern0pt}fun{\isacharunderscore}{\kern0pt}def\ null{\isacharunderscore}{\kern0pt}option{\isacharunderscore}{\kern0pt}def%
\endisatagproof
\isanewline}%
\SNIP{lemma:OclIsTypeOfABSSensor-ABSSensor-strict2-3}{%
\isatagproof
\ \ \isakeywordONE{by}\isamarkupfalse%
\ simp\endisatagproof
\isadelimproof
\endisadelimproof
}%
\SNIP{lemma:OclIsTypeOfBrakeCaliper-BrakeCaliper-strict2-0}{%
\setisabellecontext{Brake{\isacharunderscore}{\kern0pt}System}%
\isakeywordONE{lemma}\isamarkupfalse%
\ OclIsTypeOf\isactrlsub B\isactrlsub r\isactrlsub a\isactrlsub k\isactrlsub e\isactrlsub C\isactrlsub a\isactrlsub l\isactrlsub i\isactrlsub p\isactrlsub e\isactrlsub r{\isacharunderscore}{\kern0pt}BrakeCaliper{\isacharunderscore}{\kern0pt}strict{\isadigit{2}}{\isacharbrackleft}{\kern0pt}simp{\isacharbrackright}{\kern0pt}{\isacharcolon}{\kern0pt}\isanewline}%
\SNIP{lemma:OclIsTypeOfBrakeCaliper-BrakeCaliper-strict2-1}{%
\ \ {\isachardoublequoteopen}{\isacharparenleft}{\kern0pt}null{\isacharcolon}{\kern0pt}{\isacharcolon}{\kern0pt}BrakeCaliper{\isacharparenright}{\kern0pt}\ {\isachardot}{\kern0pt}oclIsTypeOf{\isacharparenleft}{\kern0pt}BrakeCaliper{\isacharparenright}{\kern0pt}\ {\isacharequal}{\kern0pt}\ true{\isachardoublequoteclose}\isadelimproof
\endisadelimproof
\isanewline}%
\SNIP{lemma:OclIsTypeOfBrakeCaliper-BrakeCaliper-strict2-2}{%
\isadelimproof
\ \ \endisadelimproof
\isatagproof
\isakeywordONE{unfolding}\isamarkupfalse%
\ OclIsTypeOf\isactrlsub B\isactrlsub r\isactrlsub a\isactrlsub k\isactrlsub e\isactrlsub C\isactrlsub a\isactrlsub l\isactrlsub i\isactrlsub p\isactrlsub e\isactrlsub r{\isacharunderscore}{\kern0pt}BrakeCaliper\ null{\isacharunderscore}{\kern0pt}fun{\isacharunderscore}{\kern0pt}def\ null{\isacharunderscore}{\kern0pt}option{\isacharunderscore}{\kern0pt}def%
\endisatagproof
\isanewline}%
\SNIP{lemma:OclIsTypeOfBrakeCaliper-BrakeCaliper-strict2-3}{%
\isatagproof
\ \ \isakeywordONE{by}\isamarkupfalse%
\ simp\endisatagproof
\isadelimproof
\endisadelimproof
}%
\SNIP{lemma:OclIsTypeOfBrakeHose-BrakeHose-strict2-0}{%
\setisabellecontext{Brake{\isacharunderscore}{\kern0pt}System}%
\isakeywordONE{lemma}\isamarkupfalse%
\ OclIsTypeOf\isactrlsub B\isactrlsub r\isactrlsub a\isactrlsub k\isactrlsub e\isactrlsub H\isactrlsub o\isactrlsub s\isactrlsub e{\isacharunderscore}{\kern0pt}BrakeHose{\isacharunderscore}{\kern0pt}strict{\isadigit{2}}{\isacharbrackleft}{\kern0pt}simp{\isacharbrackright}{\kern0pt}{\isacharcolon}{\kern0pt}\isanewline}%
\SNIP{lemma:OclIsTypeOfBrakeHose-BrakeHose-strict2-1}{%
\ \ {\isachardoublequoteopen}{\isacharparenleft}{\kern0pt}null{\isacharcolon}{\kern0pt}{\isacharcolon}{\kern0pt}BrakeHose{\isacharparenright}{\kern0pt}\ {\isachardot}{\kern0pt}oclIsTypeOf{\isacharparenleft}{\kern0pt}BrakeHose{\isacharparenright}{\kern0pt}\ {\isacharequal}{\kern0pt}\ true{\isachardoublequoteclose}\isadelimproof
\endisadelimproof
\isanewline}%
\SNIP{lemma:OclIsTypeOfBrakeHose-BrakeHose-strict2-2}{%
\isadelimproof
\ \ \endisadelimproof
\isatagproof
\isakeywordONE{unfolding}\isamarkupfalse%
\ OclIsTypeOf\isactrlsub B\isactrlsub r\isactrlsub a\isactrlsub k\isactrlsub e\isactrlsub H\isactrlsub o\isactrlsub s\isactrlsub e{\isacharunderscore}{\kern0pt}BrakeHose\ null{\isacharunderscore}{\kern0pt}fun{\isacharunderscore}{\kern0pt}def\ null{\isacharunderscore}{\kern0pt}option{\isacharunderscore}{\kern0pt}def%
\endisatagproof
\isanewline}%
\SNIP{lemma:OclIsTypeOfBrakeHose-BrakeHose-strict2-3}{%
\isatagproof
\ \ \isakeywordONE{by}\isamarkupfalse%
\ simp\endisatagproof
\isadelimproof
\endisadelimproof
}%
\SNIP{lemma:OclIsTypeOfBrakeDisk-BrakeDisk-strict2-0}{%
\setisabellecontext{Brake{\isacharunderscore}{\kern0pt}System}%
\isakeywordONE{lemma}\isamarkupfalse%
\ OclIsTypeOf\isactrlsub B\isactrlsub r\isactrlsub a\isactrlsub k\isactrlsub e\isactrlsub D\isactrlsub i\isactrlsub s\isactrlsub k{\isacharunderscore}{\kern0pt}BrakeDisk{\isacharunderscore}{\kern0pt}strict{\isadigit{2}}{\isacharbrackleft}{\kern0pt}simp{\isacharbrackright}{\kern0pt}{\isacharcolon}{\kern0pt}\isanewline}%
\SNIP{lemma:OclIsTypeOfBrakeDisk-BrakeDisk-strict2-1}{%
\ \ {\isachardoublequoteopen}{\isacharparenleft}{\kern0pt}null{\isacharcolon}{\kern0pt}{\isacharcolon}{\kern0pt}BrakeDisk{\isacharparenright}{\kern0pt}\ {\isachardot}{\kern0pt}oclIsTypeOf{\isacharparenleft}{\kern0pt}BrakeDisk{\isacharparenright}{\kern0pt}\ {\isacharequal}{\kern0pt}\ true{\isachardoublequoteclose}\isadelimproof
\endisadelimproof
\isanewline}%
\SNIP{lemma:OclIsTypeOfBrakeDisk-BrakeDisk-strict2-2}{%
\isadelimproof
\ \ \endisadelimproof
\isatagproof
\isakeywordONE{unfolding}\isamarkupfalse%
\ OclIsTypeOf\isactrlsub B\isactrlsub r\isactrlsub a\isactrlsub k\isactrlsub e\isactrlsub D\isactrlsub i\isactrlsub s\isactrlsub k{\isacharunderscore}{\kern0pt}BrakeDisk\ null{\isacharunderscore}{\kern0pt}fun{\isacharunderscore}{\kern0pt}def\ null{\isacharunderscore}{\kern0pt}option{\isacharunderscore}{\kern0pt}def%
\endisatagproof
\isanewline}%
\SNIP{lemma:OclIsTypeOfBrakeDisk-BrakeDisk-strict2-3}{%
\isatagproof
\ \ \isakeywordONE{by}\isamarkupfalse%
\ simp\endisatagproof
\isadelimproof
\endisadelimproof
}%
\SNIP{lemma:OclIsTypeOfBrakePad-BrakePad-strict2-0}{%
\setisabellecontext{Brake{\isacharunderscore}{\kern0pt}System}%
\isakeywordONE{lemma}\isamarkupfalse%
\ OclIsTypeOf\isactrlsub B\isactrlsub r\isactrlsub a\isactrlsub k\isactrlsub e\isactrlsub P\isactrlsub a\isactrlsub d{\isacharunderscore}{\kern0pt}BrakePad{\isacharunderscore}{\kern0pt}strict{\isadigit{2}}{\isacharbrackleft}{\kern0pt}simp{\isacharbrackright}{\kern0pt}{\isacharcolon}{\kern0pt}\isanewline}%
\SNIP{lemma:OclIsTypeOfBrakePad-BrakePad-strict2-1}{%
\ \ {\isachardoublequoteopen}{\isacharparenleft}{\kern0pt}null{\isacharcolon}{\kern0pt}{\isacharcolon}{\kern0pt}BrakePad{\isacharparenright}{\kern0pt}\ {\isachardot}{\kern0pt}oclIsTypeOf{\isacharparenleft}{\kern0pt}BrakePad{\isacharparenright}{\kern0pt}\ {\isacharequal}{\kern0pt}\ true{\isachardoublequoteclose}\isadelimproof
\endisadelimproof
\isanewline}%
\SNIP{lemma:OclIsTypeOfBrakePad-BrakePad-strict2-2}{%
\isadelimproof
\ \ \endisadelimproof
\isatagproof
\isakeywordONE{unfolding}\isamarkupfalse%
\ OclIsTypeOf\isactrlsub B\isactrlsub r\isactrlsub a\isactrlsub k\isactrlsub e\isactrlsub P\isactrlsub a\isactrlsub d{\isacharunderscore}{\kern0pt}BrakePad\ null{\isacharunderscore}{\kern0pt}fun{\isacharunderscore}{\kern0pt}def\ null{\isacharunderscore}{\kern0pt}option{\isacharunderscore}{\kern0pt}def%
\endisatagproof
\isanewline}%
\SNIP{lemma:OclIsTypeOfBrakePad-BrakePad-strict2-3}{%
\isatagproof
\ \ \isakeywordONE{by}\isamarkupfalse%
\ simp\endisatagproof
\isadelimproof
\endisadelimproof
}%
\SNIP{lemma:OclIsTypeOfCAD-Model-CAD-Model-strict2-0}{%
\setisabellecontext{Brake{\isacharunderscore}{\kern0pt}System}%
\isakeywordONE{lemma}\isamarkupfalse%
\ OclIsTypeOf\isactrlsub C\isactrlsub A\isactrlsub D\isactrlsub {\isacharunderscore}{\kern0pt}\isactrlsub M\isactrlsub o\isactrlsub d\isactrlsub e\isactrlsub l{\isacharunderscore}{\kern0pt}CAD{\isacharunderscore}{\kern0pt}Model{\isacharunderscore}{\kern0pt}strict{\isadigit{2}}{\isacharbrackleft}{\kern0pt}simp{\isacharbrackright}{\kern0pt}{\isacharcolon}{\kern0pt}\isanewline}%
\SNIP{lemma:OclIsTypeOfCAD-Model-CAD-Model-strict2-1}{%
\ \ {\isachardoublequoteopen}{\isacharparenleft}{\kern0pt}null{\isacharcolon}{\kern0pt}{\isacharcolon}{\kern0pt}CAD{\isacharunderscore}{\kern0pt}Model{\isacharparenright}{\kern0pt}\ {\isachardot}{\kern0pt}oclIsTypeOf{\isacharparenleft}{\kern0pt}CAD{\isacharunderscore}{\kern0pt}Model{\isacharparenright}{\kern0pt}\ {\isacharequal}{\kern0pt}\ true{\isachardoublequoteclose}\isadelimproof
\endisadelimproof
\isanewline}%
\SNIP{lemma:OclIsTypeOfCAD-Model-CAD-Model-strict2-2}{%
\isadelimproof
\ \ \endisadelimproof
\isatagproof
\isakeywordONE{unfolding}\isamarkupfalse%
\ OclIsTypeOf\isactrlsub C\isactrlsub A\isactrlsub D\isactrlsub {\isacharunderscore}{\kern0pt}\isactrlsub M\isactrlsub o\isactrlsub d\isactrlsub e\isactrlsub l{\isacharunderscore}{\kern0pt}CAD{\isacharunderscore}{\kern0pt}Model\ null{\isacharunderscore}{\kern0pt}fun{\isacharunderscore}{\kern0pt}def\ null{\isacharunderscore}{\kern0pt}option{\isacharunderscore}{\kern0pt}def%
\endisatagproof
\isanewline}%
\SNIP{lemma:OclIsTypeOfCAD-Model-CAD-Model-strict2-3}{%
\isatagproof
\ \ \isakeywordONE{by}\isamarkupfalse%
\ simp\endisatagproof
\isadelimproof
\endisadelimproof
}%
\SNIP{lemma:OclIsTypeOfNamespace-Namespace-strict2-0}{%
\setisabellecontext{Brake{\isacharunderscore}{\kern0pt}System}%
\isakeywordONE{lemma}\isamarkupfalse%
\ OclIsTypeOf\isactrlsub N\isactrlsub a\isactrlsub m\isactrlsub e\isactrlsub s\isactrlsub p\isactrlsub a\isactrlsub c\isactrlsub e{\isacharunderscore}{\kern0pt}Namespace{\isacharunderscore}{\kern0pt}strict{\isadigit{2}}{\isacharbrackleft}{\kern0pt}simp{\isacharbrackright}{\kern0pt}{\isacharcolon}{\kern0pt}\isanewline}%
\SNIP{lemma:OclIsTypeOfNamespace-Namespace-strict2-1}{%
\ \ {\isachardoublequoteopen}{\isacharparenleft}{\kern0pt}null{\isacharcolon}{\kern0pt}{\isacharcolon}{\kern0pt}Namespace{\isacharparenright}{\kern0pt}\ {\isachardot}{\kern0pt}oclIsTypeOf{\isacharparenleft}{\kern0pt}Namespace{\isacharparenright}{\kern0pt}\ {\isacharequal}{\kern0pt}\ true{\isachardoublequoteclose}\isadelimproof
\endisadelimproof
\isanewline}%
\SNIP{lemma:OclIsTypeOfNamespace-Namespace-strict2-2}{%
\isadelimproof
\ \ \endisadelimproof
\isatagproof
\isakeywordONE{unfolding}\isamarkupfalse%
\ OclIsTypeOf\isactrlsub N\isactrlsub a\isactrlsub m\isactrlsub e\isactrlsub s\isactrlsub p\isactrlsub a\isactrlsub c\isactrlsub e{\isacharunderscore}{\kern0pt}Namespace\ null{\isacharunderscore}{\kern0pt}fun{\isacharunderscore}{\kern0pt}def\ null{\isacharunderscore}{\kern0pt}option{\isacharunderscore}{\kern0pt}def%
\endisatagproof
\isanewline}%
\SNIP{lemma:OclIsTypeOfNamespace-Namespace-strict2-3}{%
\isatagproof
\ \ \isakeywordONE{by}\isamarkupfalse%
\ simp\endisatagproof
\isadelimproof
\endisadelimproof
}%
\SNIP{lemma:OclIsTypeOfParameter-Parameter-strict2-0}{%
\setisabellecontext{Brake{\isacharunderscore}{\kern0pt}System}%
\isakeywordONE{lemma}\isamarkupfalse%
\ OclIsTypeOf\isactrlsub P\isactrlsub a\isactrlsub r\isactrlsub a\isactrlsub m\isactrlsub e\isactrlsub t\isactrlsub e\isactrlsub r{\isacharunderscore}{\kern0pt}Parameter{\isacharunderscore}{\kern0pt}strict{\isadigit{2}}{\isacharbrackleft}{\kern0pt}simp{\isacharbrackright}{\kern0pt}{\isacharcolon}{\kern0pt}\isanewline}%
\SNIP{lemma:OclIsTypeOfParameter-Parameter-strict2-1}{%
\ \ {\isachardoublequoteopen}{\isacharparenleft}{\kern0pt}null{\isacharcolon}{\kern0pt}{\isacharcolon}{\kern0pt}Parameter{\isacharparenright}{\kern0pt}\ {\isachardot}{\kern0pt}oclIsTypeOf{\isacharparenleft}{\kern0pt}Parameter{\isacharparenright}{\kern0pt}\ {\isacharequal}{\kern0pt}\ true{\isachardoublequoteclose}\isadelimproof
\endisadelimproof
\isanewline}%
\SNIP{lemma:OclIsTypeOfParameter-Parameter-strict2-2}{%
\isadelimproof
\ \ \endisadelimproof
\isatagproof
\isakeywordONE{unfolding}\isamarkupfalse%
\ OclIsTypeOf\isactrlsub P\isactrlsub a\isactrlsub r\isactrlsub a\isactrlsub m\isactrlsub e\isactrlsub t\isactrlsub e\isactrlsub r{\isacharunderscore}{\kern0pt}Parameter\ null{\isacharunderscore}{\kern0pt}fun{\isacharunderscore}{\kern0pt}def\ null{\isacharunderscore}{\kern0pt}option{\isacharunderscore}{\kern0pt}def%
\endisatagproof
\isanewline}%
\SNIP{lemma:OclIsTypeOfParameter-Parameter-strict2-3}{%
\isatagproof
\ \ \isakeywordONE{by}\isamarkupfalse%
\ simp\endisatagproof
\isadelimproof
\endisadelimproof
}%
\SNIP{lemma:OclIsTypeOfNumericParameter-NumericParameter-strict2-0}{%
\setisabellecontext{Brake{\isacharunderscore}{\kern0pt}System}%
\isakeywordONE{lemma}\isamarkupfalse%
\ OclIsTypeOf\isactrlsub N\isactrlsub u\isactrlsub m\isactrlsub e\isactrlsub r\isactrlsub i\isactrlsub c\isactrlsub P\isactrlsub a\isactrlsub r\isactrlsub a\isactrlsub m\isactrlsub e\isactrlsub t\isactrlsub e\isactrlsub r{\isacharunderscore}{\kern0pt}NumericParameter{\isacharunderscore}{\kern0pt}strict{\isadigit{2}}{\isacharbrackleft}{\kern0pt}simp{\isacharbrackright}{\kern0pt}{\isacharcolon}{\kern0pt}\isanewline}%
\SNIP{lemma:OclIsTypeOfNumericParameter-NumericParameter-strict2-1}{%
\ \ {\isachardoublequoteopen}{\isacharparenleft}{\kern0pt}null{\isacharcolon}{\kern0pt}{\isacharcolon}{\kern0pt}NumericParameter{\isacharparenright}{\kern0pt}\ {\isachardot}{\kern0pt}oclIsTypeOf{\isacharparenleft}{\kern0pt}NumericParameter{\isacharparenright}{\kern0pt}\ {\isacharequal}{\kern0pt}\ true{\isachardoublequoteclose}\isadelimproof
\endisadelimproof
\isanewline}%
\SNIP{lemma:OclIsTypeOfNumericParameter-NumericParameter-strict2-2}{%
\isadelimproof
\ \ \endisadelimproof
\isatagproof
\isakeywordONE{unfolding}\isamarkupfalse%
\ OclIsTypeOf\isactrlsub N\isactrlsub u\isactrlsub m\isactrlsub e\isactrlsub r\isactrlsub i\isactrlsub c\isactrlsub P\isactrlsub a\isactrlsub r\isactrlsub a\isactrlsub m\isactrlsub e\isactrlsub t\isactrlsub e\isactrlsub r{\isacharunderscore}{\kern0pt}NumericParameter\ null{\isacharunderscore}{\kern0pt}fun{\isacharunderscore}{\kern0pt}def\ null{\isacharunderscore}{\kern0pt}option{\isacharunderscore}{\kern0pt}def%
\endisatagproof
\isanewline}%
\SNIP{lemma:OclIsTypeOfNumericParameter-NumericParameter-strict2-3}{%
\isatagproof
\ \ \isakeywordONE{by}\isamarkupfalse%
\ simp\endisatagproof
\isadelimproof
\endisadelimproof
}%
\SNIP{lemma:OclIsTypeOfStringParameter-StringParameter-strict2-0}{%
\setisabellecontext{Brake{\isacharunderscore}{\kern0pt}System}%
\isakeywordONE{lemma}\isamarkupfalse%
\ OclIsTypeOf\isactrlsub S\isactrlsub t\isactrlsub r\isactrlsub i\isactrlsub n\isactrlsub g\isactrlsub P\isactrlsub a\isactrlsub r\isactrlsub a\isactrlsub m\isactrlsub e\isactrlsub t\isactrlsub e\isactrlsub r{\isacharunderscore}{\kern0pt}StringParameter{\isacharunderscore}{\kern0pt}strict{\isadigit{2}}{\isacharbrackleft}{\kern0pt}simp{\isacharbrackright}{\kern0pt}{\isacharcolon}{\kern0pt}\isanewline}%
\SNIP{lemma:OclIsTypeOfStringParameter-StringParameter-strict2-1}{%
\ \ {\isachardoublequoteopen}{\isacharparenleft}{\kern0pt}null{\isacharcolon}{\kern0pt}{\isacharcolon}{\kern0pt}StringParameter{\isacharparenright}{\kern0pt}\ {\isachardot}{\kern0pt}oclIsTypeOf{\isacharparenleft}{\kern0pt}StringParameter{\isacharparenright}{\kern0pt}\ {\isacharequal}{\kern0pt}\ true{\isachardoublequoteclose}\isadelimproof
\endisadelimproof
\isanewline}%
\SNIP{lemma:OclIsTypeOfStringParameter-StringParameter-strict2-2}{%
\isadelimproof
\ \ \endisadelimproof
\isatagproof
\isakeywordONE{unfolding}\isamarkupfalse%
\ OclIsTypeOf\isactrlsub S\isactrlsub t\isactrlsub r\isactrlsub i\isactrlsub n\isactrlsub g\isactrlsub P\isactrlsub a\isactrlsub r\isactrlsub a\isactrlsub m\isactrlsub e\isactrlsub t\isactrlsub e\isactrlsub r{\isacharunderscore}{\kern0pt}StringParameter\ null{\isacharunderscore}{\kern0pt}fun{\isacharunderscore}{\kern0pt}def\ null{\isacharunderscore}{\kern0pt}option{\isacharunderscore}{\kern0pt}def%
\endisatagproof
\isanewline}%
\SNIP{lemma:OclIsTypeOfStringParameter-StringParameter-strict2-3}{%
\isatagproof
\ \ \isakeywordONE{by}\isamarkupfalse%
\ simp\endisatagproof
\isadelimproof
\endisadelimproof
}%
\SNIP{lemma:OclIsTypeOfBooleanParameter-BooleanParameter-strict2-0}{%
\setisabellecontext{Brake{\isacharunderscore}{\kern0pt}System}%
\isakeywordONE{lemma}\isamarkupfalse%
\ OclIsTypeOf\isactrlsub B\isactrlsub o\isactrlsub o\isactrlsub l\isactrlsub e\isactrlsub a\isactrlsub n\isactrlsub P\isactrlsub a\isactrlsub r\isactrlsub a\isactrlsub m\isactrlsub e\isactrlsub t\isactrlsub e\isactrlsub r{\isacharunderscore}{\kern0pt}BooleanParameter{\isacharunderscore}{\kern0pt}strict{\isadigit{2}}{\isacharbrackleft}{\kern0pt}simp{\isacharbrackright}{\kern0pt}{\isacharcolon}{\kern0pt}\isanewline}%
\SNIP{lemma:OclIsTypeOfBooleanParameter-BooleanParameter-strict2-1}{%
\ \ {\isachardoublequoteopen}{\isacharparenleft}{\kern0pt}null{\isacharcolon}{\kern0pt}{\isacharcolon}{\kern0pt}BooleanParameter{\isacharparenright}{\kern0pt}\ {\isachardot}{\kern0pt}oclIsTypeOf{\isacharparenleft}{\kern0pt}BooleanParameter{\isacharparenright}{\kern0pt}\ {\isacharequal}{\kern0pt}\ true{\isachardoublequoteclose}\isadelimproof
\endisadelimproof
\isanewline}%
\SNIP{lemma:OclIsTypeOfBooleanParameter-BooleanParameter-strict2-2}{%
\isadelimproof
\ \ \endisadelimproof
\isatagproof
\isakeywordONE{unfolding}\isamarkupfalse%
\ OclIsTypeOf\isactrlsub B\isactrlsub o\isactrlsub o\isactrlsub l\isactrlsub e\isactrlsub a\isactrlsub n\isactrlsub P\isactrlsub a\isactrlsub r\isactrlsub a\isactrlsub m\isactrlsub e\isactrlsub t\isactrlsub e\isactrlsub r{\isacharunderscore}{\kern0pt}BooleanParameter\ null{\isacharunderscore}{\kern0pt}fun{\isacharunderscore}{\kern0pt}def\ null{\isacharunderscore}{\kern0pt}option{\isacharunderscore}{\kern0pt}def%
\endisatagproof
\isanewline}%
\SNIP{lemma:OclIsTypeOfBooleanParameter-BooleanParameter-strict2-3}{%
\isatagproof
\ \ \isakeywordONE{by}\isamarkupfalse%
\ simp\endisatagproof
\isadelimproof
\endisadelimproof
}%
\SNIP{lemma:OclIsTypeOfBrakeComponent-ABSSensor-strict1-0}{%
\setisabellecontext{Brake{\isacharunderscore}{\kern0pt}System}%
\isakeywordONE{lemma}\isamarkupfalse%
\ OclIsTypeOf\isactrlsub B\isactrlsub r\isactrlsub a\isactrlsub k\isactrlsub e\isactrlsub C\isactrlsub o\isactrlsub m\isactrlsub p\isactrlsub o\isactrlsub n\isactrlsub e\isactrlsub n\isactrlsub t{\isacharunderscore}{\kern0pt}ABSSensor{\isacharunderscore}{\kern0pt}strict{\isadigit{1}}{\isacharbrackleft}{\kern0pt}simp{\isacharbrackright}{\kern0pt}{\isacharcolon}{\kern0pt}\isanewline}%
\SNIP{lemma:OclIsTypeOfBrakeComponent-ABSSensor-strict1-1}{%
\ \ {\isachardoublequoteopen}{\isacharparenleft}{\kern0pt}invalid{\isacharcolon}{\kern0pt}{\isacharcolon}{\kern0pt}ABSSensor{\isacharparenright}{\kern0pt}{\isachardot}{\kern0pt}oclIsTypeOf{\isacharparenleft}{\kern0pt}BrakeComponent{\isacharparenright}{\kern0pt}\ {\isacharequal}{\kern0pt}\ invalid{\isachardoublequoteclose}\isadelimproof
\endisadelimproof
\isanewline}%
\SNIP{lemma:OclIsTypeOfBrakeComponent-ABSSensor-strict1-2}{%
\isadelimproof
\ \ \endisadelimproof
\isatagproof
\isakeywordONE{by}\isamarkupfalse%
{\isacharparenleft}{\kern0pt}rule\ ext{\isacharcomma}{\kern0pt}%
\endisatagproof
\isanewline}%
\SNIP{lemma:OclIsTypeOfBrakeComponent-ABSSensor-strict1-3}{%
\isatagproof
\ \ \ \ \ \ simp\ add{\isacharcolon}{\kern0pt}\ null{\isacharunderscore}{\kern0pt}fun{\isacharunderscore}{\kern0pt}def\ null{\isacharunderscore}{\kern0pt}option{\isacharunderscore}{\kern0pt}def\ bot{\isacharunderscore}{\kern0pt}option{\isacharunderscore}{\kern0pt}def\ invalid{\isacharunderscore}{\kern0pt}def%
\endisatagproof
\isanewline}%
\SNIP{lemma:OclIsTypeOfBrakeComponent-ABSSensor-strict1-4}{%
\isatagproof
\ \ \ \ \ \ \ \ \ \ \ \ \ \ \ \ OclIsTypeOf\isactrlsub B\isactrlsub r\isactrlsub a\isactrlsub k\isactrlsub e\isactrlsub C\isactrlsub o\isactrlsub m\isactrlsub p\isactrlsub o\isactrlsub n\isactrlsub e\isactrlsub n\isactrlsub t{\isacharunderscore}{\kern0pt}ABSSensor{\isacharparenright}{\kern0pt}\endisatagproof
\isadelimproof
\endisadelimproof
}%
\SNIP{lemma:OclIsTypeOfBrakeComponent-ABSSensor-strict2-0}{%
\setisabellecontext{Brake{\isacharunderscore}{\kern0pt}System}%
\isakeywordONE{lemma}\isamarkupfalse%
\ OclIsTypeOf\isactrlsub B\isactrlsub r\isactrlsub a\isactrlsub k\isactrlsub e\isactrlsub C\isactrlsub o\isactrlsub m\isactrlsub p\isactrlsub o\isactrlsub n\isactrlsub e\isactrlsub n\isactrlsub t{\isacharunderscore}{\kern0pt}ABSSensor{\isacharunderscore}{\kern0pt}strict{\isadigit{2}}{\isacharbrackleft}{\kern0pt}simp{\isacharbrackright}{\kern0pt}{\isacharcolon}{\kern0pt}\isanewline}%
\SNIP{lemma:OclIsTypeOfBrakeComponent-ABSSensor-strict2-1}{%
\ \ {\isachardoublequoteopen}{\isacharparenleft}{\kern0pt}null{\isacharcolon}{\kern0pt}{\isacharcolon}{\kern0pt}ABSSensor{\isacharparenright}{\kern0pt}{\isachardot}{\kern0pt}oclIsTypeOf{\isacharparenleft}{\kern0pt}BrakeComponent{\isacharparenright}{\kern0pt}\ {\isacharequal}{\kern0pt}\ true{\isachardoublequoteclose}\isadelimproof
\endisadelimproof
\isanewline}%
\SNIP{lemma:OclIsTypeOfBrakeComponent-ABSSensor-strict2-2}{%
\isadelimproof
\ \ \endisadelimproof
\isatagproof
\isakeywordONE{by}\isamarkupfalse%
{\isacharparenleft}{\kern0pt}rule\ ext{\isacharcomma}{\kern0pt}%
\endisatagproof
\isanewline}%
\SNIP{lemma:OclIsTypeOfBrakeComponent-ABSSensor-strict2-3}{%
\isatagproof
\ \ \ \ \ \ simp\ add{\isacharcolon}{\kern0pt}\ null{\isacharunderscore}{\kern0pt}fun{\isacharunderscore}{\kern0pt}def\ null{\isacharunderscore}{\kern0pt}option{\isacharunderscore}{\kern0pt}def\ bot{\isacharunderscore}{\kern0pt}option{\isacharunderscore}{\kern0pt}def\ invalid{\isacharunderscore}{\kern0pt}def%
\endisatagproof
\isanewline}%
\SNIP{lemma:OclIsTypeOfBrakeComponent-ABSSensor-strict2-4}{%
\isatagproof
\ \ \ \ \ \ \ \ \ \ \ \ \ \ \ \ OclIsTypeOf\isactrlsub B\isactrlsub r\isactrlsub a\isactrlsub k\isactrlsub e\isactrlsub C\isactrlsub o\isactrlsub m\isactrlsub p\isactrlsub o\isactrlsub n\isactrlsub e\isactrlsub n\isactrlsub t{\isacharunderscore}{\kern0pt}ABSSensor{\isacharparenright}{\kern0pt}\endisatagproof
\isadelimproof
\endisadelimproof
}%
\SNIP{lemma:OclIsTypeOfBrakeComponent-BrakeCaliper-strict1-0}{%
\setisabellecontext{Brake{\isacharunderscore}{\kern0pt}System}%
\isakeywordONE{lemma}\isamarkupfalse%
\ OclIsTypeOf\isactrlsub B\isactrlsub r\isactrlsub a\isactrlsub k\isactrlsub e\isactrlsub C\isactrlsub o\isactrlsub m\isactrlsub p\isactrlsub o\isactrlsub n\isactrlsub e\isactrlsub n\isactrlsub t{\isacharunderscore}{\kern0pt}BrakeCaliper{\isacharunderscore}{\kern0pt}strict{\isadigit{1}}{\isacharbrackleft}{\kern0pt}simp{\isacharbrackright}{\kern0pt}{\isacharcolon}{\kern0pt}\isanewline}%
\SNIP{lemma:OclIsTypeOfBrakeComponent-BrakeCaliper-strict1-1}{%
\ \ {\isachardoublequoteopen}{\isacharparenleft}{\kern0pt}invalid{\isacharcolon}{\kern0pt}{\isacharcolon}{\kern0pt}BrakeCaliper{\isacharparenright}{\kern0pt}{\isachardot}{\kern0pt}oclIsTypeOf{\isacharparenleft}{\kern0pt}BrakeComponent{\isacharparenright}{\kern0pt}\ {\isacharequal}{\kern0pt}\ invalid{\isachardoublequoteclose}\isadelimproof
\endisadelimproof
\isanewline}%
\SNIP{lemma:OclIsTypeOfBrakeComponent-BrakeCaliper-strict1-2}{%
\isadelimproof
\ \ \endisadelimproof
\isatagproof
\isakeywordONE{by}\isamarkupfalse%
{\isacharparenleft}{\kern0pt}rule\ ext{\isacharcomma}{\kern0pt}%
\endisatagproof
\isanewline}%
\SNIP{lemma:OclIsTypeOfBrakeComponent-BrakeCaliper-strict1-3}{%
\isatagproof
\ \ \ \ \ \ simp\ add{\isacharcolon}{\kern0pt}\ null{\isacharunderscore}{\kern0pt}fun{\isacharunderscore}{\kern0pt}def\ null{\isacharunderscore}{\kern0pt}option{\isacharunderscore}{\kern0pt}def\ bot{\isacharunderscore}{\kern0pt}option{\isacharunderscore}{\kern0pt}def\ invalid{\isacharunderscore}{\kern0pt}def%
\endisatagproof
\isanewline}%
\SNIP{lemma:OclIsTypeOfBrakeComponent-BrakeCaliper-strict1-4}{%
\isatagproof
\ \ \ \ \ \ \ \ \ \ \ \ \ \ \ \ OclIsTypeOf\isactrlsub B\isactrlsub r\isactrlsub a\isactrlsub k\isactrlsub e\isactrlsub C\isactrlsub o\isactrlsub m\isactrlsub p\isactrlsub o\isactrlsub n\isactrlsub e\isactrlsub n\isactrlsub t{\isacharunderscore}{\kern0pt}BrakeCaliper{\isacharparenright}{\kern0pt}\endisatagproof
\isadelimproof
\endisadelimproof
}%
\SNIP{lemma:OclIsTypeOfBrakeComponent-BrakeCaliper-strict2-0}{%
\setisabellecontext{Brake{\isacharunderscore}{\kern0pt}System}%
\isakeywordONE{lemma}\isamarkupfalse%
\ OclIsTypeOf\isactrlsub B\isactrlsub r\isactrlsub a\isactrlsub k\isactrlsub e\isactrlsub C\isactrlsub o\isactrlsub m\isactrlsub p\isactrlsub o\isactrlsub n\isactrlsub e\isactrlsub n\isactrlsub t{\isacharunderscore}{\kern0pt}BrakeCaliper{\isacharunderscore}{\kern0pt}strict{\isadigit{2}}{\isacharbrackleft}{\kern0pt}simp{\isacharbrackright}{\kern0pt}{\isacharcolon}{\kern0pt}\isanewline}%
\SNIP{lemma:OclIsTypeOfBrakeComponent-BrakeCaliper-strict2-1}{%
\ \ {\isachardoublequoteopen}{\isacharparenleft}{\kern0pt}null{\isacharcolon}{\kern0pt}{\isacharcolon}{\kern0pt}BrakeCaliper{\isacharparenright}{\kern0pt}{\isachardot}{\kern0pt}oclIsTypeOf{\isacharparenleft}{\kern0pt}BrakeComponent{\isacharparenright}{\kern0pt}\ {\isacharequal}{\kern0pt}\ true{\isachardoublequoteclose}\isadelimproof
\endisadelimproof
\isanewline}%
\SNIP{lemma:OclIsTypeOfBrakeComponent-BrakeCaliper-strict2-2}{%
\isadelimproof
\ \ \endisadelimproof
\isatagproof
\isakeywordONE{by}\isamarkupfalse%
{\isacharparenleft}{\kern0pt}rule\ ext{\isacharcomma}{\kern0pt}%
\endisatagproof
\isanewline}%
\SNIP{lemma:OclIsTypeOfBrakeComponent-BrakeCaliper-strict2-3}{%
\isatagproof
\ \ \ \ \ \ simp\ add{\isacharcolon}{\kern0pt}\ null{\isacharunderscore}{\kern0pt}fun{\isacharunderscore}{\kern0pt}def\ null{\isacharunderscore}{\kern0pt}option{\isacharunderscore}{\kern0pt}def\ bot{\isacharunderscore}{\kern0pt}option{\isacharunderscore}{\kern0pt}def\ invalid{\isacharunderscore}{\kern0pt}def%
\endisatagproof
\isanewline}%
\SNIP{lemma:OclIsTypeOfBrakeComponent-BrakeCaliper-strict2-4}{%
\isatagproof
\ \ \ \ \ \ \ \ \ \ \ \ \ \ \ \ OclIsTypeOf\isactrlsub B\isactrlsub r\isactrlsub a\isactrlsub k\isactrlsub e\isactrlsub C\isactrlsub o\isactrlsub m\isactrlsub p\isactrlsub o\isactrlsub n\isactrlsub e\isactrlsub n\isactrlsub t{\isacharunderscore}{\kern0pt}BrakeCaliper{\isacharparenright}{\kern0pt}\endisatagproof
\isadelimproof
\endisadelimproof
}%
\SNIP{lemma:OclIsTypeOfBrakeComponent-BrakeHose-strict1-0}{%
\setisabellecontext{Brake{\isacharunderscore}{\kern0pt}System}%
\isakeywordONE{lemma}\isamarkupfalse%
\ OclIsTypeOf\isactrlsub B\isactrlsub r\isactrlsub a\isactrlsub k\isactrlsub e\isactrlsub C\isactrlsub o\isactrlsub m\isactrlsub p\isactrlsub o\isactrlsub n\isactrlsub e\isactrlsub n\isactrlsub t{\isacharunderscore}{\kern0pt}BrakeHose{\isacharunderscore}{\kern0pt}strict{\isadigit{1}}{\isacharbrackleft}{\kern0pt}simp{\isacharbrackright}{\kern0pt}{\isacharcolon}{\kern0pt}\isanewline}%
\SNIP{lemma:OclIsTypeOfBrakeComponent-BrakeHose-strict1-1}{%
\ \ {\isachardoublequoteopen}{\isacharparenleft}{\kern0pt}invalid{\isacharcolon}{\kern0pt}{\isacharcolon}{\kern0pt}BrakeHose{\isacharparenright}{\kern0pt}{\isachardot}{\kern0pt}oclIsTypeOf{\isacharparenleft}{\kern0pt}BrakeComponent{\isacharparenright}{\kern0pt}\ {\isacharequal}{\kern0pt}\ invalid{\isachardoublequoteclose}\isadelimproof
\endisadelimproof
\isanewline}%
\SNIP{lemma:OclIsTypeOfBrakeComponent-BrakeHose-strict1-2}{%
\isadelimproof
\ \ \endisadelimproof
\isatagproof
\isakeywordONE{by}\isamarkupfalse%
{\isacharparenleft}{\kern0pt}rule\ ext{\isacharcomma}{\kern0pt}%
\endisatagproof
\isanewline}%
\SNIP{lemma:OclIsTypeOfBrakeComponent-BrakeHose-strict1-3}{%
\isatagproof
\ \ \ \ \ \ simp\ add{\isacharcolon}{\kern0pt}\ null{\isacharunderscore}{\kern0pt}fun{\isacharunderscore}{\kern0pt}def\ null{\isacharunderscore}{\kern0pt}option{\isacharunderscore}{\kern0pt}def\ bot{\isacharunderscore}{\kern0pt}option{\isacharunderscore}{\kern0pt}def\ invalid{\isacharunderscore}{\kern0pt}def%
\endisatagproof
\isanewline}%
\SNIP{lemma:OclIsTypeOfBrakeComponent-BrakeHose-strict1-4}{%
\isatagproof
\ \ \ \ \ \ \ \ \ \ \ \ \ \ \ \ OclIsTypeOf\isactrlsub B\isactrlsub r\isactrlsub a\isactrlsub k\isactrlsub e\isactrlsub C\isactrlsub o\isactrlsub m\isactrlsub p\isactrlsub o\isactrlsub n\isactrlsub e\isactrlsub n\isactrlsub t{\isacharunderscore}{\kern0pt}BrakeHose{\isacharparenright}{\kern0pt}\endisatagproof
\isadelimproof
\endisadelimproof
}%
\SNIP{lemma:OclIsTypeOfBrakeComponent-BrakeHose-strict2-0}{%
\setisabellecontext{Brake{\isacharunderscore}{\kern0pt}System}%
\isakeywordONE{lemma}\isamarkupfalse%
\ OclIsTypeOf\isactrlsub B\isactrlsub r\isactrlsub a\isactrlsub k\isactrlsub e\isactrlsub C\isactrlsub o\isactrlsub m\isactrlsub p\isactrlsub o\isactrlsub n\isactrlsub e\isactrlsub n\isactrlsub t{\isacharunderscore}{\kern0pt}BrakeHose{\isacharunderscore}{\kern0pt}strict{\isadigit{2}}{\isacharbrackleft}{\kern0pt}simp{\isacharbrackright}{\kern0pt}{\isacharcolon}{\kern0pt}\isanewline}%
\SNIP{lemma:OclIsTypeOfBrakeComponent-BrakeHose-strict2-1}{%
\ \ {\isachardoublequoteopen}{\isacharparenleft}{\kern0pt}null{\isacharcolon}{\kern0pt}{\isacharcolon}{\kern0pt}BrakeHose{\isacharparenright}{\kern0pt}{\isachardot}{\kern0pt}oclIsTypeOf{\isacharparenleft}{\kern0pt}BrakeComponent{\isacharparenright}{\kern0pt}\ {\isacharequal}{\kern0pt}\ true{\isachardoublequoteclose}\isadelimproof
\endisadelimproof
\isanewline}%
\SNIP{lemma:OclIsTypeOfBrakeComponent-BrakeHose-strict2-2}{%
\isadelimproof
\ \ \endisadelimproof
\isatagproof
\isakeywordONE{by}\isamarkupfalse%
{\isacharparenleft}{\kern0pt}rule\ ext{\isacharcomma}{\kern0pt}%
\endisatagproof
\isanewline}%
\SNIP{lemma:OclIsTypeOfBrakeComponent-BrakeHose-strict2-3}{%
\isatagproof
\ \ \ \ \ \ simp\ add{\isacharcolon}{\kern0pt}\ null{\isacharunderscore}{\kern0pt}fun{\isacharunderscore}{\kern0pt}def\ null{\isacharunderscore}{\kern0pt}option{\isacharunderscore}{\kern0pt}def\ bot{\isacharunderscore}{\kern0pt}option{\isacharunderscore}{\kern0pt}def\ invalid{\isacharunderscore}{\kern0pt}def%
\endisatagproof
\isanewline}%
\SNIP{lemma:OclIsTypeOfBrakeComponent-BrakeHose-strict2-4}{%
\isatagproof
\ \ \ \ \ \ \ \ \ \ \ \ \ \ \ \ OclIsTypeOf\isactrlsub B\isactrlsub r\isactrlsub a\isactrlsub k\isactrlsub e\isactrlsub C\isactrlsub o\isactrlsub m\isactrlsub p\isactrlsub o\isactrlsub n\isactrlsub e\isactrlsub n\isactrlsub t{\isacharunderscore}{\kern0pt}BrakeHose{\isacharparenright}{\kern0pt}\endisatagproof
\isadelimproof
\endisadelimproof
}%
\SNIP{lemma:OclIsTypeOfBrakeComponent-BrakeDisk-strict1-0}{%
\setisabellecontext{Brake{\isacharunderscore}{\kern0pt}System}%
\isakeywordONE{lemma}\isamarkupfalse%
\ OclIsTypeOf\isactrlsub B\isactrlsub r\isactrlsub a\isactrlsub k\isactrlsub e\isactrlsub C\isactrlsub o\isactrlsub m\isactrlsub p\isactrlsub o\isactrlsub n\isactrlsub e\isactrlsub n\isactrlsub t{\isacharunderscore}{\kern0pt}BrakeDisk{\isacharunderscore}{\kern0pt}strict{\isadigit{1}}{\isacharbrackleft}{\kern0pt}simp{\isacharbrackright}{\kern0pt}{\isacharcolon}{\kern0pt}\isanewline}%
\SNIP{lemma:OclIsTypeOfBrakeComponent-BrakeDisk-strict1-1}{%
\ \ {\isachardoublequoteopen}{\isacharparenleft}{\kern0pt}invalid{\isacharcolon}{\kern0pt}{\isacharcolon}{\kern0pt}BrakeDisk{\isacharparenright}{\kern0pt}{\isachardot}{\kern0pt}oclIsTypeOf{\isacharparenleft}{\kern0pt}BrakeComponent{\isacharparenright}{\kern0pt}\ {\isacharequal}{\kern0pt}\ invalid{\isachardoublequoteclose}\isadelimproof
\endisadelimproof
\isanewline}%
\SNIP{lemma:OclIsTypeOfBrakeComponent-BrakeDisk-strict1-2}{%
\isadelimproof
\ \ \endisadelimproof
\isatagproof
\isakeywordONE{by}\isamarkupfalse%
{\isacharparenleft}{\kern0pt}rule\ ext{\isacharcomma}{\kern0pt}%
\endisatagproof
\isanewline}%
\SNIP{lemma:OclIsTypeOfBrakeComponent-BrakeDisk-strict1-3}{%
\isatagproof
\ \ \ \ \ \ simp\ add{\isacharcolon}{\kern0pt}\ null{\isacharunderscore}{\kern0pt}fun{\isacharunderscore}{\kern0pt}def\ null{\isacharunderscore}{\kern0pt}option{\isacharunderscore}{\kern0pt}def\ bot{\isacharunderscore}{\kern0pt}option{\isacharunderscore}{\kern0pt}def\ invalid{\isacharunderscore}{\kern0pt}def%
\endisatagproof
\isanewline}%
\SNIP{lemma:OclIsTypeOfBrakeComponent-BrakeDisk-strict1-4}{%
\isatagproof
\ \ \ \ \ \ \ \ \ \ \ \ \ \ \ \ OclIsTypeOf\isactrlsub B\isactrlsub r\isactrlsub a\isactrlsub k\isactrlsub e\isactrlsub C\isactrlsub o\isactrlsub m\isactrlsub p\isactrlsub o\isactrlsub n\isactrlsub e\isactrlsub n\isactrlsub t{\isacharunderscore}{\kern0pt}BrakeDisk{\isacharparenright}{\kern0pt}\endisatagproof
\isadelimproof
\endisadelimproof
}%
\SNIP{lemma:OclIsTypeOfBrakeComponent-BrakeDisk-strict2-0}{%
\setisabellecontext{Brake{\isacharunderscore}{\kern0pt}System}%
\isakeywordONE{lemma}\isamarkupfalse%
\ OclIsTypeOf\isactrlsub B\isactrlsub r\isactrlsub a\isactrlsub k\isactrlsub e\isactrlsub C\isactrlsub o\isactrlsub m\isactrlsub p\isactrlsub o\isactrlsub n\isactrlsub e\isactrlsub n\isactrlsub t{\isacharunderscore}{\kern0pt}BrakeDisk{\isacharunderscore}{\kern0pt}strict{\isadigit{2}}{\isacharbrackleft}{\kern0pt}simp{\isacharbrackright}{\kern0pt}{\isacharcolon}{\kern0pt}\isanewline}%
\SNIP{lemma:OclIsTypeOfBrakeComponent-BrakeDisk-strict2-1}{%
\ \ {\isachardoublequoteopen}{\isacharparenleft}{\kern0pt}null{\isacharcolon}{\kern0pt}{\isacharcolon}{\kern0pt}BrakeDisk{\isacharparenright}{\kern0pt}{\isachardot}{\kern0pt}oclIsTypeOf{\isacharparenleft}{\kern0pt}BrakeComponent{\isacharparenright}{\kern0pt}\ {\isacharequal}{\kern0pt}\ true{\isachardoublequoteclose}\isadelimproof
\endisadelimproof
\isanewline}%
\SNIP{lemma:OclIsTypeOfBrakeComponent-BrakeDisk-strict2-2}{%
\isadelimproof
\ \ \endisadelimproof
\isatagproof
\isakeywordONE{by}\isamarkupfalse%
{\isacharparenleft}{\kern0pt}rule\ ext{\isacharcomma}{\kern0pt}%
\endisatagproof
\isanewline}%
\SNIP{lemma:OclIsTypeOfBrakeComponent-BrakeDisk-strict2-3}{%
\isatagproof
\ \ \ \ \ \ simp\ add{\isacharcolon}{\kern0pt}\ null{\isacharunderscore}{\kern0pt}fun{\isacharunderscore}{\kern0pt}def\ null{\isacharunderscore}{\kern0pt}option{\isacharunderscore}{\kern0pt}def\ bot{\isacharunderscore}{\kern0pt}option{\isacharunderscore}{\kern0pt}def\ invalid{\isacharunderscore}{\kern0pt}def%
\endisatagproof
\isanewline}%
\SNIP{lemma:OclIsTypeOfBrakeComponent-BrakeDisk-strict2-4}{%
\isatagproof
\ \ \ \ \ \ \ \ \ \ \ \ \ \ \ \ OclIsTypeOf\isactrlsub B\isactrlsub r\isactrlsub a\isactrlsub k\isactrlsub e\isactrlsub C\isactrlsub o\isactrlsub m\isactrlsub p\isactrlsub o\isactrlsub n\isactrlsub e\isactrlsub n\isactrlsub t{\isacharunderscore}{\kern0pt}BrakeDisk{\isacharparenright}{\kern0pt}\endisatagproof
\isadelimproof
\endisadelimproof
}%
\SNIP{lemma:OclIsTypeOfBrakeComponent-BrakePad-strict1-0}{%
\setisabellecontext{Brake{\isacharunderscore}{\kern0pt}System}%
\isakeywordONE{lemma}\isamarkupfalse%
\ OclIsTypeOf\isactrlsub B\isactrlsub r\isactrlsub a\isactrlsub k\isactrlsub e\isactrlsub C\isactrlsub o\isactrlsub m\isactrlsub p\isactrlsub o\isactrlsub n\isactrlsub e\isactrlsub n\isactrlsub t{\isacharunderscore}{\kern0pt}BrakePad{\isacharunderscore}{\kern0pt}strict{\isadigit{1}}{\isacharbrackleft}{\kern0pt}simp{\isacharbrackright}{\kern0pt}{\isacharcolon}{\kern0pt}\isanewline}%
\SNIP{lemma:OclIsTypeOfBrakeComponent-BrakePad-strict1-1}{%
\ \ {\isachardoublequoteopen}{\isacharparenleft}{\kern0pt}invalid{\isacharcolon}{\kern0pt}{\isacharcolon}{\kern0pt}BrakePad{\isacharparenright}{\kern0pt}{\isachardot}{\kern0pt}oclIsTypeOf{\isacharparenleft}{\kern0pt}BrakeComponent{\isacharparenright}{\kern0pt}\ {\isacharequal}{\kern0pt}\ invalid{\isachardoublequoteclose}\isadelimproof
\endisadelimproof
\isanewline}%
\SNIP{lemma:OclIsTypeOfBrakeComponent-BrakePad-strict1-2}{%
\isadelimproof
\ \ \endisadelimproof
\isatagproof
\isakeywordONE{by}\isamarkupfalse%
{\isacharparenleft}{\kern0pt}rule\ ext{\isacharcomma}{\kern0pt}%
\endisatagproof
\isanewline}%
\SNIP{lemma:OclIsTypeOfBrakeComponent-BrakePad-strict1-3}{%
\isatagproof
\ \ \ \ \ \ simp\ add{\isacharcolon}{\kern0pt}\ null{\isacharunderscore}{\kern0pt}fun{\isacharunderscore}{\kern0pt}def\ null{\isacharunderscore}{\kern0pt}option{\isacharunderscore}{\kern0pt}def\ bot{\isacharunderscore}{\kern0pt}option{\isacharunderscore}{\kern0pt}def\ invalid{\isacharunderscore}{\kern0pt}def%
\endisatagproof
\isanewline}%
\SNIP{lemma:OclIsTypeOfBrakeComponent-BrakePad-strict1-4}{%
\isatagproof
\ \ \ \ \ \ \ \ \ \ \ \ \ \ \ \ OclIsTypeOf\isactrlsub B\isactrlsub r\isactrlsub a\isactrlsub k\isactrlsub e\isactrlsub C\isactrlsub o\isactrlsub m\isactrlsub p\isactrlsub o\isactrlsub n\isactrlsub e\isactrlsub n\isactrlsub t{\isacharunderscore}{\kern0pt}BrakePad{\isacharparenright}{\kern0pt}\endisatagproof
\isadelimproof
\endisadelimproof
}%
\SNIP{lemma:OclIsTypeOfBrakeComponent-BrakePad-strict2-0}{%
\setisabellecontext{Brake{\isacharunderscore}{\kern0pt}System}%
\isakeywordONE{lemma}\isamarkupfalse%
\ OclIsTypeOf\isactrlsub B\isactrlsub r\isactrlsub a\isactrlsub k\isactrlsub e\isactrlsub C\isactrlsub o\isactrlsub m\isactrlsub p\isactrlsub o\isactrlsub n\isactrlsub e\isactrlsub n\isactrlsub t{\isacharunderscore}{\kern0pt}BrakePad{\isacharunderscore}{\kern0pt}strict{\isadigit{2}}{\isacharbrackleft}{\kern0pt}simp{\isacharbrackright}{\kern0pt}{\isacharcolon}{\kern0pt}\isanewline}%
\SNIP{lemma:OclIsTypeOfBrakeComponent-BrakePad-strict2-1}{%
\ \ {\isachardoublequoteopen}{\isacharparenleft}{\kern0pt}null{\isacharcolon}{\kern0pt}{\isacharcolon}{\kern0pt}BrakePad{\isacharparenright}{\kern0pt}{\isachardot}{\kern0pt}oclIsTypeOf{\isacharparenleft}{\kern0pt}BrakeComponent{\isacharparenright}{\kern0pt}\ {\isacharequal}{\kern0pt}\ true{\isachardoublequoteclose}\isadelimproof
\endisadelimproof
\isanewline}%
\SNIP{lemma:OclIsTypeOfBrakeComponent-BrakePad-strict2-2}{%
\isadelimproof
\ \ \endisadelimproof
\isatagproof
\isakeywordONE{by}\isamarkupfalse%
{\isacharparenleft}{\kern0pt}rule\ ext{\isacharcomma}{\kern0pt}%
\endisatagproof
\isanewline}%
\SNIP{lemma:OclIsTypeOfBrakeComponent-BrakePad-strict2-3}{%
\isatagproof
\ \ \ \ \ \ simp\ add{\isacharcolon}{\kern0pt}\ null{\isacharunderscore}{\kern0pt}fun{\isacharunderscore}{\kern0pt}def\ null{\isacharunderscore}{\kern0pt}option{\isacharunderscore}{\kern0pt}def\ bot{\isacharunderscore}{\kern0pt}option{\isacharunderscore}{\kern0pt}def\ invalid{\isacharunderscore}{\kern0pt}def%
\endisatagproof
\isanewline}%
\SNIP{lemma:OclIsTypeOfBrakeComponent-BrakePad-strict2-4}{%
\isatagproof
\ \ \ \ \ \ \ \ \ \ \ \ \ \ \ \ OclIsTypeOf\isactrlsub B\isactrlsub r\isactrlsub a\isactrlsub k\isactrlsub e\isactrlsub C\isactrlsub o\isactrlsub m\isactrlsub p\isactrlsub o\isactrlsub n\isactrlsub e\isactrlsub n\isactrlsub t{\isacharunderscore}{\kern0pt}BrakePad{\isacharparenright}{\kern0pt}\endisatagproof
\isadelimproof
\endisadelimproof
}%
\SNIP{lemma:OclIsTypeOfParameter-NumericParameter-strict1-0}{%
\setisabellecontext{Brake{\isacharunderscore}{\kern0pt}System}%
\isakeywordONE{lemma}\isamarkupfalse%
\ OclIsTypeOf\isactrlsub P\isactrlsub a\isactrlsub r\isactrlsub a\isactrlsub m\isactrlsub e\isactrlsub t\isactrlsub e\isactrlsub r{\isacharunderscore}{\kern0pt}NumericParameter{\isacharunderscore}{\kern0pt}strict{\isadigit{1}}{\isacharbrackleft}{\kern0pt}simp{\isacharbrackright}{\kern0pt}{\isacharcolon}{\kern0pt}\isanewline}%
\SNIP{lemma:OclIsTypeOfParameter-NumericParameter-strict1-1}{%
\ \ {\isachardoublequoteopen}{\isacharparenleft}{\kern0pt}invalid{\isacharcolon}{\kern0pt}{\isacharcolon}{\kern0pt}NumericParameter{\isacharparenright}{\kern0pt}{\isachardot}{\kern0pt}oclIsTypeOf{\isacharparenleft}{\kern0pt}Parameter{\isacharparenright}{\kern0pt}\ {\isacharequal}{\kern0pt}\ invalid{\isachardoublequoteclose}\isadelimproof
\endisadelimproof
\isanewline}%
\SNIP{lemma:OclIsTypeOfParameter-NumericParameter-strict1-2}{%
\isadelimproof
\ \ \endisadelimproof
\isatagproof
\isakeywordONE{by}\isamarkupfalse%
{\isacharparenleft}{\kern0pt}rule\ ext{\isacharcomma}{\kern0pt}%
\endisatagproof
\isanewline}%
\SNIP{lemma:OclIsTypeOfParameter-NumericParameter-strict1-3}{%
\isatagproof
\ \ \ \ \ \ simp\ add{\isacharcolon}{\kern0pt}\ null{\isacharunderscore}{\kern0pt}fun{\isacharunderscore}{\kern0pt}def\ null{\isacharunderscore}{\kern0pt}option{\isacharunderscore}{\kern0pt}def\ bot{\isacharunderscore}{\kern0pt}option{\isacharunderscore}{\kern0pt}def\ invalid{\isacharunderscore}{\kern0pt}def%
\endisatagproof
\isanewline}%
\SNIP{lemma:OclIsTypeOfParameter-NumericParameter-strict1-4}{%
\isatagproof
\ \ \ \ \ \ \ \ \ \ \ \ \ \ \ \ OclIsTypeOf\isactrlsub P\isactrlsub a\isactrlsub r\isactrlsub a\isactrlsub m\isactrlsub e\isactrlsub t\isactrlsub e\isactrlsub r{\isacharunderscore}{\kern0pt}NumericParameter{\isacharparenright}{\kern0pt}\endisatagproof
\isadelimproof
\endisadelimproof
}%
\SNIP{lemma:OclIsTypeOfParameter-NumericParameter-strict2-0}{%
\setisabellecontext{Brake{\isacharunderscore}{\kern0pt}System}%
\isakeywordONE{lemma}\isamarkupfalse%
\ OclIsTypeOf\isactrlsub P\isactrlsub a\isactrlsub r\isactrlsub a\isactrlsub m\isactrlsub e\isactrlsub t\isactrlsub e\isactrlsub r{\isacharunderscore}{\kern0pt}NumericParameter{\isacharunderscore}{\kern0pt}strict{\isadigit{2}}{\isacharbrackleft}{\kern0pt}simp{\isacharbrackright}{\kern0pt}{\isacharcolon}{\kern0pt}\isanewline}%
\SNIP{lemma:OclIsTypeOfParameter-NumericParameter-strict2-1}{%
\ \ {\isachardoublequoteopen}{\isacharparenleft}{\kern0pt}null{\isacharcolon}{\kern0pt}{\isacharcolon}{\kern0pt}NumericParameter{\isacharparenright}{\kern0pt}{\isachardot}{\kern0pt}oclIsTypeOf{\isacharparenleft}{\kern0pt}Parameter{\isacharparenright}{\kern0pt}\ {\isacharequal}{\kern0pt}\ true{\isachardoublequoteclose}\isadelimproof
\endisadelimproof
\isanewline}%
\SNIP{lemma:OclIsTypeOfParameter-NumericParameter-strict2-2}{%
\isadelimproof
\ \ \endisadelimproof
\isatagproof
\isakeywordONE{by}\isamarkupfalse%
{\isacharparenleft}{\kern0pt}rule\ ext{\isacharcomma}{\kern0pt}%
\endisatagproof
\isanewline}%
\SNIP{lemma:OclIsTypeOfParameter-NumericParameter-strict2-3}{%
\isatagproof
\ \ \ \ \ \ simp\ add{\isacharcolon}{\kern0pt}\ null{\isacharunderscore}{\kern0pt}fun{\isacharunderscore}{\kern0pt}def\ null{\isacharunderscore}{\kern0pt}option{\isacharunderscore}{\kern0pt}def\ bot{\isacharunderscore}{\kern0pt}option{\isacharunderscore}{\kern0pt}def\ invalid{\isacharunderscore}{\kern0pt}def%
\endisatagproof
\isanewline}%
\SNIP{lemma:OclIsTypeOfParameter-NumericParameter-strict2-4}{%
\isatagproof
\ \ \ \ \ \ \ \ \ \ \ \ \ \ \ \ OclIsTypeOf\isactrlsub P\isactrlsub a\isactrlsub r\isactrlsub a\isactrlsub m\isactrlsub e\isactrlsub t\isactrlsub e\isactrlsub r{\isacharunderscore}{\kern0pt}NumericParameter{\isacharparenright}{\kern0pt}\endisatagproof
\isadelimproof
\endisadelimproof
}%
\SNIP{lemma:OclIsTypeOfParameter-StringParameter-strict1-0}{%
\setisabellecontext{Brake{\isacharunderscore}{\kern0pt}System}%
\isakeywordONE{lemma}\isamarkupfalse%
\ OclIsTypeOf\isactrlsub P\isactrlsub a\isactrlsub r\isactrlsub a\isactrlsub m\isactrlsub e\isactrlsub t\isactrlsub e\isactrlsub r{\isacharunderscore}{\kern0pt}StringParameter{\isacharunderscore}{\kern0pt}strict{\isadigit{1}}{\isacharbrackleft}{\kern0pt}simp{\isacharbrackright}{\kern0pt}{\isacharcolon}{\kern0pt}\isanewline}%
\SNIP{lemma:OclIsTypeOfParameter-StringParameter-strict1-1}{%
\ \ {\isachardoublequoteopen}{\isacharparenleft}{\kern0pt}invalid{\isacharcolon}{\kern0pt}{\isacharcolon}{\kern0pt}StringParameter{\isacharparenright}{\kern0pt}{\isachardot}{\kern0pt}oclIsTypeOf{\isacharparenleft}{\kern0pt}Parameter{\isacharparenright}{\kern0pt}\ {\isacharequal}{\kern0pt}\ invalid{\isachardoublequoteclose}\isadelimproof
\endisadelimproof
\isanewline}%
\SNIP{lemma:OclIsTypeOfParameter-StringParameter-strict1-2}{%
\isadelimproof
\ \ \endisadelimproof
\isatagproof
\isakeywordONE{by}\isamarkupfalse%
{\isacharparenleft}{\kern0pt}rule\ ext{\isacharcomma}{\kern0pt}%
\endisatagproof
\isanewline}%
\SNIP{lemma:OclIsTypeOfParameter-StringParameter-strict1-3}{%
\isatagproof
\ \ \ \ \ \ simp\ add{\isacharcolon}{\kern0pt}\ null{\isacharunderscore}{\kern0pt}fun{\isacharunderscore}{\kern0pt}def\ null{\isacharunderscore}{\kern0pt}option{\isacharunderscore}{\kern0pt}def\ bot{\isacharunderscore}{\kern0pt}option{\isacharunderscore}{\kern0pt}def\ invalid{\isacharunderscore}{\kern0pt}def%
\endisatagproof
\isanewline}%
\SNIP{lemma:OclIsTypeOfParameter-StringParameter-strict1-4}{%
\isatagproof
\ \ \ \ \ \ \ \ \ \ \ \ \ \ \ \ OclIsTypeOf\isactrlsub P\isactrlsub a\isactrlsub r\isactrlsub a\isactrlsub m\isactrlsub e\isactrlsub t\isactrlsub e\isactrlsub r{\isacharunderscore}{\kern0pt}StringParameter{\isacharparenright}{\kern0pt}\endisatagproof
\isadelimproof
\endisadelimproof
}%
\SNIP{lemma:OclIsTypeOfParameter-StringParameter-strict2-0}{%
\setisabellecontext{Brake{\isacharunderscore}{\kern0pt}System}%
\isakeywordONE{lemma}\isamarkupfalse%
\ OclIsTypeOf\isactrlsub P\isactrlsub a\isactrlsub r\isactrlsub a\isactrlsub m\isactrlsub e\isactrlsub t\isactrlsub e\isactrlsub r{\isacharunderscore}{\kern0pt}StringParameter{\isacharunderscore}{\kern0pt}strict{\isadigit{2}}{\isacharbrackleft}{\kern0pt}simp{\isacharbrackright}{\kern0pt}{\isacharcolon}{\kern0pt}\isanewline}%
\SNIP{lemma:OclIsTypeOfParameter-StringParameter-strict2-1}{%
\ \ {\isachardoublequoteopen}{\isacharparenleft}{\kern0pt}null{\isacharcolon}{\kern0pt}{\isacharcolon}{\kern0pt}StringParameter{\isacharparenright}{\kern0pt}{\isachardot}{\kern0pt}oclIsTypeOf{\isacharparenleft}{\kern0pt}Parameter{\isacharparenright}{\kern0pt}\ {\isacharequal}{\kern0pt}\ true{\isachardoublequoteclose}\isadelimproof
\endisadelimproof
\isanewline}%
\SNIP{lemma:OclIsTypeOfParameter-StringParameter-strict2-2}{%
\isadelimproof
\ \ \endisadelimproof
\isatagproof
\isakeywordONE{by}\isamarkupfalse%
{\isacharparenleft}{\kern0pt}rule\ ext{\isacharcomma}{\kern0pt}%
\endisatagproof
\isanewline}%
\SNIP{lemma:OclIsTypeOfParameter-StringParameter-strict2-3}{%
\isatagproof
\ \ \ \ \ \ simp\ add{\isacharcolon}{\kern0pt}\ null{\isacharunderscore}{\kern0pt}fun{\isacharunderscore}{\kern0pt}def\ null{\isacharunderscore}{\kern0pt}option{\isacharunderscore}{\kern0pt}def\ bot{\isacharunderscore}{\kern0pt}option{\isacharunderscore}{\kern0pt}def\ invalid{\isacharunderscore}{\kern0pt}def%
\endisatagproof
\isanewline}%
\SNIP{lemma:OclIsTypeOfParameter-StringParameter-strict2-4}{%
\isatagproof
\ \ \ \ \ \ \ \ \ \ \ \ \ \ \ \ OclIsTypeOf\isactrlsub P\isactrlsub a\isactrlsub r\isactrlsub a\isactrlsub m\isactrlsub e\isactrlsub t\isactrlsub e\isactrlsub r{\isacharunderscore}{\kern0pt}StringParameter{\isacharparenright}{\kern0pt}\endisatagproof
\isadelimproof
\endisadelimproof
}%
\SNIP{lemma:OclIsTypeOfParameter-BooleanParameter-strict1-0}{%
\setisabellecontext{Brake{\isacharunderscore}{\kern0pt}System}%
\isakeywordONE{lemma}\isamarkupfalse%
\ OclIsTypeOf\isactrlsub P\isactrlsub a\isactrlsub r\isactrlsub a\isactrlsub m\isactrlsub e\isactrlsub t\isactrlsub e\isactrlsub r{\isacharunderscore}{\kern0pt}BooleanParameter{\isacharunderscore}{\kern0pt}strict{\isadigit{1}}{\isacharbrackleft}{\kern0pt}simp{\isacharbrackright}{\kern0pt}{\isacharcolon}{\kern0pt}\isanewline}%
\SNIP{lemma:OclIsTypeOfParameter-BooleanParameter-strict1-1}{%
\ \ {\isachardoublequoteopen}{\isacharparenleft}{\kern0pt}invalid{\isacharcolon}{\kern0pt}{\isacharcolon}{\kern0pt}BooleanParameter{\isacharparenright}{\kern0pt}{\isachardot}{\kern0pt}oclIsTypeOf{\isacharparenleft}{\kern0pt}Parameter{\isacharparenright}{\kern0pt}\ {\isacharequal}{\kern0pt}\ invalid{\isachardoublequoteclose}\isadelimproof
\endisadelimproof
\isanewline}%
\SNIP{lemma:OclIsTypeOfParameter-BooleanParameter-strict1-2}{%
\isadelimproof
\ \ \endisadelimproof
\isatagproof
\isakeywordONE{by}\isamarkupfalse%
{\isacharparenleft}{\kern0pt}rule\ ext{\isacharcomma}{\kern0pt}%
\endisatagproof
\isanewline}%
\SNIP{lemma:OclIsTypeOfParameter-BooleanParameter-strict1-3}{%
\isatagproof
\ \ \ \ \ \ simp\ add{\isacharcolon}{\kern0pt}\ null{\isacharunderscore}{\kern0pt}fun{\isacharunderscore}{\kern0pt}def\ null{\isacharunderscore}{\kern0pt}option{\isacharunderscore}{\kern0pt}def\ bot{\isacharunderscore}{\kern0pt}option{\isacharunderscore}{\kern0pt}def\ invalid{\isacharunderscore}{\kern0pt}def%
\endisatagproof
\isanewline}%
\SNIP{lemma:OclIsTypeOfParameter-BooleanParameter-strict1-4}{%
\isatagproof
\ \ \ \ \ \ \ \ \ \ \ \ \ \ \ \ OclIsTypeOf\isactrlsub P\isactrlsub a\isactrlsub r\isactrlsub a\isactrlsub m\isactrlsub e\isactrlsub t\isactrlsub e\isactrlsub r{\isacharunderscore}{\kern0pt}BooleanParameter{\isacharparenright}{\kern0pt}\endisatagproof
\isadelimproof
\endisadelimproof
}%
\SNIP{lemma:OclIsTypeOfParameter-BooleanParameter-strict2-0}{%
\setisabellecontext{Brake{\isacharunderscore}{\kern0pt}System}%
\isakeywordONE{lemma}\isamarkupfalse%
\ OclIsTypeOf\isactrlsub P\isactrlsub a\isactrlsub r\isactrlsub a\isactrlsub m\isactrlsub e\isactrlsub t\isactrlsub e\isactrlsub r{\isacharunderscore}{\kern0pt}BooleanParameter{\isacharunderscore}{\kern0pt}strict{\isadigit{2}}{\isacharbrackleft}{\kern0pt}simp{\isacharbrackright}{\kern0pt}{\isacharcolon}{\kern0pt}\isanewline}%
\SNIP{lemma:OclIsTypeOfParameter-BooleanParameter-strict2-1}{%
\ \ {\isachardoublequoteopen}{\isacharparenleft}{\kern0pt}null{\isacharcolon}{\kern0pt}{\isacharcolon}{\kern0pt}BooleanParameter{\isacharparenright}{\kern0pt}{\isachardot}{\kern0pt}oclIsTypeOf{\isacharparenleft}{\kern0pt}Parameter{\isacharparenright}{\kern0pt}\ {\isacharequal}{\kern0pt}\ true{\isachardoublequoteclose}\isadelimproof
\endisadelimproof
\isanewline}%
\SNIP{lemma:OclIsTypeOfParameter-BooleanParameter-strict2-2}{%
\isadelimproof
\ \ \endisadelimproof
\isatagproof
\isakeywordONE{by}\isamarkupfalse%
{\isacharparenleft}{\kern0pt}rule\ ext{\isacharcomma}{\kern0pt}%
\endisatagproof
\isanewline}%
\SNIP{lemma:OclIsTypeOfParameter-BooleanParameter-strict2-3}{%
\isatagproof
\ \ \ \ \ \ simp\ add{\isacharcolon}{\kern0pt}\ null{\isacharunderscore}{\kern0pt}fun{\isacharunderscore}{\kern0pt}def\ null{\isacharunderscore}{\kern0pt}option{\isacharunderscore}{\kern0pt}def\ bot{\isacharunderscore}{\kern0pt}option{\isacharunderscore}{\kern0pt}def\ invalid{\isacharunderscore}{\kern0pt}def%
\endisatagproof
\isanewline}%
\SNIP{lemma:OclIsTypeOfParameter-BooleanParameter-strict2-4}{%
\isatagproof
\ \ \ \ \ \ \ \ \ \ \ \ \ \ \ \ OclIsTypeOf\isactrlsub P\isactrlsub a\isactrlsub r\isactrlsub a\isactrlsub m\isactrlsub e\isactrlsub t\isactrlsub e\isactrlsub r{\isacharunderscore}{\kern0pt}BooleanParameter{\isacharparenright}{\kern0pt}\endisatagproof
\isadelimproof
\endisadelimproof
}%
\SNIP{subsection:694a93-0}{%
\setisabellecontext{Brake{\isacharunderscore}{\kern0pt}System}%
\isadelimdocument
\endisadelimdocument
\isatagdocument
OCL Usage of OclIsKindOf\isamarkuptrue%
\endisatagdocument
\isadelimdocument
\endisadelimdocument
}%
\SNIP{subsubsection:fd361a-0}{%
\setisabellecontext{Brake{\isacharunderscore}{\kern0pt}System}%
\isadelimdocument
\endisadelimdocument
\isatagdocument
General Heap Accessors\isamarkuptrue%
\endisatagdocument
\isadelimdocument
\endisadelimdocument
}%
\SNIP{definition:prestate-0}{%
\setisabellecontext{Brake{\isacharunderscore}{\kern0pt}System}%
\isakeywordONE{definition}\isamarkupfalse%
\ pre\isactrlsub s\isactrlsub t\isactrlsub a\isactrlsub t\isactrlsub e\ {\isacharcolon}{\kern0pt}{\isacharcolon}{\kern0pt}\ {\isachardoublequoteopen}{\isacharprime}{\kern0pt}{\isasymAA}\ {\isasymtimes}\ {\isacharprime}{\kern0pt}{\isasymBB}\ {\isasymRightarrow}\ {\isacharprime}{\kern0pt}{\isasymAA}{\isachardoublequoteclose}\ \isakeywordTWO{where}\isanewline}%
\SNIP{definition:prestate-1}{%
\ \ {\isachardoublequoteopen}pre\isactrlsub s\isactrlsub t\isactrlsub a\isactrlsub t\isactrlsub e\ {\isasymequiv}\ fst{\isachardoublequoteclose}}%
\SNIP{definition:poststate-0}{%
\setisabellecontext{Brake{\isacharunderscore}{\kern0pt}System}%
\isakeywordONE{definition}\isamarkupfalse%
\ post\isactrlsub s\isactrlsub t\isactrlsub a\isactrlsub t\isactrlsub e\ {\isacharcolon}{\kern0pt}{\isacharcolon}{\kern0pt}\ {\isachardoublequoteopen}{\isacharprime}{\kern0pt}{\isasymAA}\ {\isasymtimes}\ {\isacharprime}{\kern0pt}{\isasymBB}\ {\isasymRightarrow}\ {\isacharprime}{\kern0pt}{\isasymBB}{\isachardoublequoteclose}\ \isakeywordTWO{where}\isanewline}%
\SNIP{definition:poststate-1}{%
\ \ {\isachardoublequoteopen}post\isactrlsub s\isactrlsub t\isactrlsub a\isactrlsub t\isactrlsub e\ {\isasymequiv}\ snd{\isachardoublequoteclose}}%
\SNIP{definition:reconst--base-0}{%
\setisabellecontext{Brake{\isacharunderscore}{\kern0pt}System}%
\isakeywordONE{definition}\isamarkupfalse%
\ reconst\isactrlsub {\isasymT}\isactrlsub {\isacharunderscore}{\kern0pt}\isactrlsub b\isactrlsub a\isactrlsub s\isactrlsub e\ {\isacharcolon}{\kern0pt}{\isacharcolon}{\kern0pt}\ {\isachardoublequoteopen}{\isacharparenleft}{\kern0pt}{\isacharprime}{\kern0pt}{\isasymtau}\ {\isasymRightarrow}\ {\isacharparenleft}{\kern0pt}{\isasymAA}{\isacharcomma}{\kern0pt}\ {\isasymlangle}{\isasymlangle}{\isacharprime}{\kern0pt}{\isasymtau}{\isasymrangle}\isactrlsub {\isasymbottom}{\isasymrangle}\isactrlsub {\isasymbottom}{\isacharparenright}{\kern0pt}\ val{\isacharparenright}{\kern0pt}\ {\isasymRightarrow}\ {\isacharprime}{\kern0pt}{\isasymtau}\ {\isasymRightarrow}\isanewline}%
\SNIP{definition:reconst--base-1}{%
\ \ \ \ \ \ \ \ \ \ \ \ \ \ \ \ \ \ \ \ \ \ \ \ \ \ \ \ \ \ \ \ {\isacharparenleft}{\kern0pt}{\isasymAA}{\isacharcomma}{\kern0pt}\ {\isasymlangle}{\isasymlangle}{\isacharprime}{\kern0pt}{\isasymtau}{\isasymrangle}\isactrlsub {\isasymbottom}{\isasymrangle}\isactrlsub {\isasymbottom}{\isacharparenright}{\kern0pt}\ val{\isachardoublequoteclose}\ \isakeywordTWO{where}\isanewline}%
\SNIP{definition:reconst--base-2}{%
\ \ {\isachardoublequoteopen}reconst\isactrlsub {\isasymT}\isactrlsub {\isacharunderscore}{\kern0pt}\isactrlsub b\isactrlsub a\isactrlsub s\isactrlsub e\ {\isasymequiv}\ {\isacharparenleft}{\kern0pt}{\isasymlambda}\ {\isacharparenleft}{\kern0pt}convert\ {\isacharcolon}{\kern0pt}{\isacharcolon}{\kern0pt}\ {\isacharprime}{\kern0pt}{\isasymtau}\ {\isasymRightarrow}\ {\isacharparenleft}{\kern0pt}{\isasymAA}{\isacharcomma}{\kern0pt}\ {\isasymlangle}{\isasymlangle}{\isacharprime}{\kern0pt}{\isasymtau}{\isasymrangle}\isactrlsub {\isasymbottom}{\isasymrangle}\isactrlsub {\isasymbottom}{\isacharparenright}{\kern0pt}\ val{\isacharparenright}{\kern0pt}\ {\isacharparenleft}{\kern0pt}{\isasymtau}{\isacharcolon}{\kern0pt}{\isacharcolon}{\kern0pt}{\isacharprime}{\kern0pt}{\isasymtau}{\isacharparenright}{\kern0pt}{\isachardot}{\kern0pt}\ convert\ {\isasymtau}{\isacharparenright}{\kern0pt}{\isachardoublequoteclose}}%
\SNIP{definition:listflatten-0}{%
\setisabellecontext{Brake{\isacharunderscore}{\kern0pt}System}%
\isakeywordONE{definition}\isamarkupfalse%
\ list\isactrlsub f\isactrlsub l\isactrlsub a\isactrlsub t\isactrlsub t\isactrlsub e\isactrlsub n\ {\isacharcolon}{\kern0pt}{\isacharcolon}{\kern0pt}\ {\isachardoublequoteopen}oid\ list\ list\ {\isasymRightarrow}\ oid\ list{\isachardoublequoteclose}\ \isakeywordTWO{where}\isanewline}%
\SNIP{definition:listflatten-1}{%
\ \ {\isachardoublequoteopen}list\isactrlsub f\isactrlsub l\isactrlsub a\isactrlsub t\isactrlsub t\isactrlsub e\isactrlsub n\ {\isasymequiv}\ {\isacharparenleft}{\kern0pt}{\isasymlambda}\ ls\isactrlsub {\isadigit{1}}\ {\isacharcolon}{\kern0pt}{\isacharcolon}{\kern0pt}\ oid\ list\ list{\isachardot}{\kern0pt}\isanewline}%
\SNIP{definition:listflatten-2}{%
\ \ \ \ \ \ foldl\ {\isacharparenleft}{\kern0pt}{\isasymlambda}\ oids\isactrlsub {\isadigit{1}}\ {\isacharcolon}{\kern0pt}{\isacharcolon}{\kern0pt}\ {\isacharunderscore}{\kern0pt}\ list{\isachardot}{\kern0pt}\isanewline}%
\SNIP{definition:listflatten-3}{%
\ \ \ \ \ \ \ \ {\isacharparenleft}{\kern0pt}{\isasymlambda}\ ls\isactrlsub {\isadigit{2}}\ {\isacharcolon}{\kern0pt}{\isacharcolon}{\kern0pt}\ {\isacharunderscore}{\kern0pt}\ list{\isachardot}{\kern0pt}\ foldl\ {\isacharparenleft}{\kern0pt}{\isasymlambda}\ oids\isactrlsub {\isadigit{2}}\ {\isacharcolon}{\kern0pt}{\isacharcolon}{\kern0pt}\ {\isacharunderscore}{\kern0pt}\ list{\isachardot}{\kern0pt}\ {\isacharparenleft}{\kern0pt}{\isasymlambda}\ l\ {\isacharcolon}{\kern0pt}{\isacharcolon}{\kern0pt}\ {\isacharunderscore}{\kern0pt}{\isachardot}{\kern0pt}\ Cons\ l\ oids\isactrlsub {\isadigit{2}}{\isacharparenright}{\kern0pt}{\isacharparenright}{\kern0pt}\ oids\isactrlsub {\isadigit{1}}\ {\isacharparenleft}{\kern0pt}rev\ ls\isactrlsub {\isadigit{2}}{\isacharparenright}{\kern0pt}{\isacharparenright}{\kern0pt}{\isacharparenright}{\kern0pt}\isanewline}%
\SNIP{definition:listflatten-4}{%
\ \ \ \ \ \ \ \ \ \ Nil\ {\isacharparenleft}{\kern0pt}rev\ ls\isactrlsub {\isadigit{1}}{\isacharparenright}{\kern0pt}{\isacharparenright}{\kern0pt}{\isachardoublequoteclose}}%
\SNIP{definition:switch2-1-0}{%
\setisabellecontext{Brake{\isacharunderscore}{\kern0pt}System}%
\isakeywordONE{definition}\isamarkupfalse%
\ switch\isactrlsub {\isadigit{2}}{\isacharunderscore}{\kern0pt}{\isadigit{1}}\ {\isacharcolon}{\kern0pt}{\isacharcolon}{\kern0pt}\ {\isachardoublequoteopen}{\isacharprime}{\kern0pt}{\isasymalpha}\ list\ {\isasymRightarrow}\ {\isacharprime}{\kern0pt}{\isasymalpha}\ {\isasymtimes}\ {\isacharprime}{\kern0pt}{\isasymalpha}{\isachardoublequoteclose}\ \isakeywordTWO{where}\isanewline}%
\SNIP{definition:switch2-1-1}{%
\ \ {\isachardoublequoteopen}switch\isactrlsub {\isadigit{2}}{\isacharunderscore}{\kern0pt}{\isadigit{1}}\ {\isacharequal}{\kern0pt}\ {\isacharparenleft}{\kern0pt}{\isasymlambda}\ {\isacharbrackleft}{\kern0pt}x{\isacharcomma}{\kern0pt}\ y{\isacharbrackright}{\kern0pt}\ \ \ \ {\isasymRightarrow}\ {\isacharparenleft}{\kern0pt}x{\isacharcomma}{\kern0pt}\ y{\isacharparenright}{\kern0pt}{\isacharparenright}{\kern0pt}{\isachardoublequoteclose}}%
\SNIP{definition:switch2-2-0}{%
\setisabellecontext{Brake{\isacharunderscore}{\kern0pt}System}%
\isakeywordONE{definition}\isamarkupfalse%
\ switch\isactrlsub {\isadigit{2}}{\isacharunderscore}{\kern0pt}{\isadigit{2}}\ {\isacharcolon}{\kern0pt}{\isacharcolon}{\kern0pt}\ {\isachardoublequoteopen}{\isacharprime}{\kern0pt}{\isasymalpha}\ list\ {\isasymRightarrow}\ {\isacharprime}{\kern0pt}{\isasymalpha}\ {\isasymtimes}\ {\isacharprime}{\kern0pt}{\isasymalpha}{\isachardoublequoteclose}\ \isakeywordTWO{where}\isanewline}%
\SNIP{definition:switch2-2-1}{%
\ \ {\isachardoublequoteopen}switch\isactrlsub {\isadigit{2}}{\isacharunderscore}{\kern0pt}{\isadigit{2}}\ {\isacharequal}{\kern0pt}\ {\isacharparenleft}{\kern0pt}{\isasymlambda}\ {\isacharbrackleft}{\kern0pt}x{\isacharcomma}{\kern0pt}\ y{\isacharbrackright}{\kern0pt}\ \ \ \ {\isasymRightarrow}\ {\isacharparenleft}{\kern0pt}y{\isacharcomma}{\kern0pt}\ x{\isacharparenright}{\kern0pt}{\isacharparenright}{\kern0pt}{\isachardoublequoteclose}}%
\SNIP{definition:switch3-1-0}{%
\setisabellecontext{Brake{\isacharunderscore}{\kern0pt}System}%
\isakeywordONE{definition}\isamarkupfalse%
\ switch\isactrlsub {\isadigit{3}}{\isacharunderscore}{\kern0pt}{\isadigit{1}}\ {\isacharcolon}{\kern0pt}{\isacharcolon}{\kern0pt}\ {\isachardoublequoteopen}{\isacharprime}{\kern0pt}{\isasymalpha}\ list\ {\isasymRightarrow}\ {\isacharprime}{\kern0pt}{\isasymalpha}\ {\isasymtimes}\ {\isacharprime}{\kern0pt}{\isasymalpha}{\isachardoublequoteclose}\ \isakeywordTWO{where}\isanewline}%
\SNIP{definition:switch3-1-1}{%
\ \ {\isachardoublequoteopen}switch\isactrlsub {\isadigit{3}}{\isacharunderscore}{\kern0pt}{\isadigit{1}}\ {\isacharequal}{\kern0pt}\ {\isacharparenleft}{\kern0pt}{\isasymlambda}\ {\isacharbrackleft}{\kern0pt}x{\isacharcomma}{\kern0pt}\ y{\isacharcomma}{\kern0pt}\ z{\isacharbrackright}{\kern0pt}\ {\isasymRightarrow}\ {\isacharparenleft}{\kern0pt}x{\isacharcomma}{\kern0pt}\ y{\isacharparenright}{\kern0pt}{\isacharparenright}{\kern0pt}{\isachardoublequoteclose}}%
\SNIP{definition:switch3-2-0}{%
\setisabellecontext{Brake{\isacharunderscore}{\kern0pt}System}%
\isakeywordONE{definition}\isamarkupfalse%
\ switch\isactrlsub {\isadigit{3}}{\isacharunderscore}{\kern0pt}{\isadigit{2}}\ {\isacharcolon}{\kern0pt}{\isacharcolon}{\kern0pt}\ {\isachardoublequoteopen}{\isacharprime}{\kern0pt}{\isasymalpha}\ list\ {\isasymRightarrow}\ {\isacharprime}{\kern0pt}{\isasymalpha}\ {\isasymtimes}\ {\isacharprime}{\kern0pt}{\isasymalpha}{\isachardoublequoteclose}\ \isakeywordTWO{where}\isanewline}%
\SNIP{definition:switch3-2-1}{%
\ \ {\isachardoublequoteopen}switch\isactrlsub {\isadigit{3}}{\isacharunderscore}{\kern0pt}{\isadigit{2}}\ {\isacharequal}{\kern0pt}\ {\isacharparenleft}{\kern0pt}{\isasymlambda}\ {\isacharbrackleft}{\kern0pt}x{\isacharcomma}{\kern0pt}\ y{\isacharcomma}{\kern0pt}\ z{\isacharbrackright}{\kern0pt}\ {\isasymRightarrow}\ {\isacharparenleft}{\kern0pt}x{\isacharcomma}{\kern0pt}\ z{\isacharparenright}{\kern0pt}{\isacharparenright}{\kern0pt}{\isachardoublequoteclose}}%
\SNIP{definition:switch3-3-0}{%
\setisabellecontext{Brake{\isacharunderscore}{\kern0pt}System}%
\isakeywordONE{definition}\isamarkupfalse%
\ switch\isactrlsub {\isadigit{3}}{\isacharunderscore}{\kern0pt}{\isadigit{3}}\ {\isacharcolon}{\kern0pt}{\isacharcolon}{\kern0pt}\ {\isachardoublequoteopen}{\isacharprime}{\kern0pt}{\isasymalpha}\ list\ {\isasymRightarrow}\ {\isacharprime}{\kern0pt}{\isasymalpha}\ {\isasymtimes}\ {\isacharprime}{\kern0pt}{\isasymalpha}{\isachardoublequoteclose}\ \isakeywordTWO{where}\isanewline}%
\SNIP{definition:switch3-3-1}{%
\ \ {\isachardoublequoteopen}switch\isactrlsub {\isadigit{3}}{\isacharunderscore}{\kern0pt}{\isadigit{3}}\ {\isacharequal}{\kern0pt}\ {\isacharparenleft}{\kern0pt}{\isasymlambda}\ {\isacharbrackleft}{\kern0pt}x{\isacharcomma}{\kern0pt}\ y{\isacharcomma}{\kern0pt}\ z{\isacharbrackright}{\kern0pt}\ {\isasymRightarrow}\ {\isacharparenleft}{\kern0pt}y{\isacharcomma}{\kern0pt}\ x{\isacharparenright}{\kern0pt}{\isacharparenright}{\kern0pt}{\isachardoublequoteclose}}%
\SNIP{definition:switch3-4-0}{%
\setisabellecontext{Brake{\isacharunderscore}{\kern0pt}System}%
\isakeywordONE{definition}\isamarkupfalse%
\ switch\isactrlsub {\isadigit{3}}{\isacharunderscore}{\kern0pt}{\isadigit{4}}\ {\isacharcolon}{\kern0pt}{\isacharcolon}{\kern0pt}\ {\isachardoublequoteopen}{\isacharprime}{\kern0pt}{\isasymalpha}\ list\ {\isasymRightarrow}\ {\isacharprime}{\kern0pt}{\isasymalpha}\ {\isasymtimes}\ {\isacharprime}{\kern0pt}{\isasymalpha}{\isachardoublequoteclose}\ \isakeywordTWO{where}\isanewline}%
\SNIP{definition:switch3-4-1}{%
\ \ {\isachardoublequoteopen}switch\isactrlsub {\isadigit{3}}{\isacharunderscore}{\kern0pt}{\isadigit{4}}\ {\isacharequal}{\kern0pt}\ {\isacharparenleft}{\kern0pt}{\isasymlambda}\ {\isacharbrackleft}{\kern0pt}x{\isacharcomma}{\kern0pt}\ y{\isacharcomma}{\kern0pt}\ z{\isacharbrackright}{\kern0pt}\ {\isasymRightarrow}\ {\isacharparenleft}{\kern0pt}y{\isacharcomma}{\kern0pt}\ z{\isacharparenright}{\kern0pt}{\isacharparenright}{\kern0pt}{\isachardoublequoteclose}}%
\SNIP{definition:switch3-5-0}{%
\setisabellecontext{Brake{\isacharunderscore}{\kern0pt}System}%
\isakeywordONE{definition}\isamarkupfalse%
\ switch\isactrlsub {\isadigit{3}}{\isacharunderscore}{\kern0pt}{\isadigit{5}}\ {\isacharcolon}{\kern0pt}{\isacharcolon}{\kern0pt}\ {\isachardoublequoteopen}{\isacharprime}{\kern0pt}{\isasymalpha}\ list\ {\isasymRightarrow}\ {\isacharprime}{\kern0pt}{\isasymalpha}\ {\isasymtimes}\ {\isacharprime}{\kern0pt}{\isasymalpha}{\isachardoublequoteclose}\ \isakeywordTWO{where}\isanewline}%
\SNIP{definition:switch3-5-1}{%
\ \ {\isachardoublequoteopen}switch\isactrlsub {\isadigit{3}}{\isacharunderscore}{\kern0pt}{\isadigit{5}}\ {\isacharequal}{\kern0pt}\ {\isacharparenleft}{\kern0pt}{\isasymlambda}\ {\isacharbrackleft}{\kern0pt}x{\isacharcomma}{\kern0pt}\ y\ {\isacharcomma}{\kern0pt}z{\isacharbrackright}{\kern0pt}\ {\isasymRightarrow}\ {\isacharparenleft}{\kern0pt}z{\isacharcomma}{\kern0pt}\ x{\isacharparenright}{\kern0pt}{\isacharparenright}{\kern0pt}{\isachardoublequoteclose}}%
\SNIP{definition:switch3-6-0}{%
\setisabellecontext{Brake{\isacharunderscore}{\kern0pt}System}%
\isakeywordONE{definition}\isamarkupfalse%
\ switch\isactrlsub {\isadigit{3}}{\isacharunderscore}{\kern0pt}{\isadigit{6}}\ {\isacharcolon}{\kern0pt}{\isacharcolon}{\kern0pt}\ {\isachardoublequoteopen}{\isacharprime}{\kern0pt}{\isasymalpha}\ list\ {\isasymRightarrow}\ {\isacharprime}{\kern0pt}{\isasymalpha}\ {\isasymtimes}\ {\isacharprime}{\kern0pt}{\isasymalpha}{\isachardoublequoteclose}\ \isakeywordTWO{where}\isanewline}%
\SNIP{definition:switch3-6-1}{%
\ \ {\isachardoublequoteopen}switch\isactrlsub {\isadigit{3}}{\isacharunderscore}{\kern0pt}{\isadigit{6}}\ {\isacharequal}{\kern0pt}\ {\isacharparenleft}{\kern0pt}{\isasymlambda}\ {\isacharbrackleft}{\kern0pt}x{\isacharcomma}{\kern0pt}\ y{\isacharcomma}{\kern0pt}\ z{\isacharbrackright}{\kern0pt}\ {\isasymRightarrow}\ {\isacharparenleft}{\kern0pt}z{\isacharcomma}{\kern0pt}\ y{\isacharparenright}{\kern0pt}{\isacharparenright}{\kern0pt}{\isachardoublequoteclose}}%
\SNIP{subsubsection:7d4465-0}{%
\setisabellecontext{Brake{\isacharunderscore}{\kern0pt}System}%
\isadelimdocument
\endisadelimdocument
\isatagdocument
OclIsKindOf Definitions\isamarkuptrue%
\endisatagdocument
\isadelimdocument
\endisadelimdocument
}%
\SNIP{consts:OclIsKindOfBrakeSystem-0}{%
\setisabellecontext{Brake{\isacharunderscore}{\kern0pt}System}%
\isakeywordONE{consts}\isamarkupfalse%
\ OclIsKindOf\isactrlsub B\isactrlsub r\isactrlsub a\isactrlsub k\isactrlsub e\isactrlsub S\isactrlsub y\isactrlsub s\isactrlsub t\isactrlsub e\isactrlsub m\ {\isacharcolon}{\kern0pt}{\isacharcolon}{\kern0pt}\ {\isachardoublequoteopen}{\isacharprime}{\kern0pt}{\isasymalpha}\ {\isasymRightarrow}\ Boolean{\isachardoublequoteclose}\ {\isacharparenleft}{\kern0pt}{\isachardoublequoteopen}{\isacharparenleft}{\kern0pt}{\isacharunderscore}{\kern0pt}{\isacharparenright}{\kern0pt}{\isachardot}{\kern0pt}oclIsKindOf{\isacharprime}{\kern0pt}{\isacharparenleft}{\kern0pt}BrakeSystem{\isacharprime}{\kern0pt}{\isacharparenright}{\kern0pt}{\isachardoublequoteclose}{\isacharparenright}{\kern0pt}}%
\SNIP{consts:OclIsKindOfBrakeComponent-0}{%
\setisabellecontext{Brake{\isacharunderscore}{\kern0pt}System}%
\isakeywordONE{consts}\isamarkupfalse%
\ OclIsKindOf\isactrlsub B\isactrlsub r\isactrlsub a\isactrlsub k\isactrlsub e\isactrlsub C\isactrlsub o\isactrlsub m\isactrlsub p\isactrlsub o\isactrlsub n\isactrlsub e\isactrlsub n\isactrlsub t\ {\isacharcolon}{\kern0pt}{\isacharcolon}{\kern0pt}\ {\isachardoublequoteopen}{\isacharprime}{\kern0pt}{\isasymalpha}\ {\isasymRightarrow}\ Boolean{\isachardoublequoteclose}\ {\isacharparenleft}{\kern0pt}{\isachardoublequoteopen}{\isacharparenleft}{\kern0pt}{\isacharunderscore}{\kern0pt}{\isacharparenright}{\kern0pt}{\isachardot}{\kern0pt}oclIsKindOf{\isacharprime}{\kern0pt}{\isacharparenleft}{\kern0pt}BrakeComponent{\isacharprime}{\kern0pt}{\isacharparenright}{\kern0pt}{\isachardoublequoteclose}{\isacharparenright}{\kern0pt}}%
\SNIP{consts:OclIsKindOfABSSensor-0}{%
\setisabellecontext{Brake{\isacharunderscore}{\kern0pt}System}%
\isakeywordONE{consts}\isamarkupfalse%
\ OclIsKindOf\isactrlsub A\isactrlsub B\isactrlsub S\isactrlsub S\isactrlsub e\isactrlsub n\isactrlsub s\isactrlsub o\isactrlsub r\ {\isacharcolon}{\kern0pt}{\isacharcolon}{\kern0pt}\ {\isachardoublequoteopen}{\isacharprime}{\kern0pt}{\isasymalpha}\ {\isasymRightarrow}\ Boolean{\isachardoublequoteclose}\ {\isacharparenleft}{\kern0pt}{\isachardoublequoteopen}{\isacharparenleft}{\kern0pt}{\isacharunderscore}{\kern0pt}{\isacharparenright}{\kern0pt}{\isachardot}{\kern0pt}oclIsKindOf{\isacharprime}{\kern0pt}{\isacharparenleft}{\kern0pt}ABSSensor{\isacharprime}{\kern0pt}{\isacharparenright}{\kern0pt}{\isachardoublequoteclose}{\isacharparenright}{\kern0pt}}%
\SNIP{consts:OclIsKindOfBrakeCaliper-0}{%
\setisabellecontext{Brake{\isacharunderscore}{\kern0pt}System}%
\isakeywordONE{consts}\isamarkupfalse%
\ OclIsKindOf\isactrlsub B\isactrlsub r\isactrlsub a\isactrlsub k\isactrlsub e\isactrlsub C\isactrlsub a\isactrlsub l\isactrlsub i\isactrlsub p\isactrlsub e\isactrlsub r\ {\isacharcolon}{\kern0pt}{\isacharcolon}{\kern0pt}\ {\isachardoublequoteopen}{\isacharprime}{\kern0pt}{\isasymalpha}\ {\isasymRightarrow}\ Boolean{\isachardoublequoteclose}\ {\isacharparenleft}{\kern0pt}{\isachardoublequoteopen}{\isacharparenleft}{\kern0pt}{\isacharunderscore}{\kern0pt}{\isacharparenright}{\kern0pt}{\isachardot}{\kern0pt}oclIsKindOf{\isacharprime}{\kern0pt}{\isacharparenleft}{\kern0pt}BrakeCaliper{\isacharprime}{\kern0pt}{\isacharparenright}{\kern0pt}{\isachardoublequoteclose}{\isacharparenright}{\kern0pt}}%
\SNIP{consts:OclIsKindOfBrakeHose-0}{%
\setisabellecontext{Brake{\isacharunderscore}{\kern0pt}System}%
\isakeywordONE{consts}\isamarkupfalse%
\ OclIsKindOf\isactrlsub B\isactrlsub r\isactrlsub a\isactrlsub k\isactrlsub e\isactrlsub H\isactrlsub o\isactrlsub s\isactrlsub e\ {\isacharcolon}{\kern0pt}{\isacharcolon}{\kern0pt}\ {\isachardoublequoteopen}{\isacharprime}{\kern0pt}{\isasymalpha}\ {\isasymRightarrow}\ Boolean{\isachardoublequoteclose}\ {\isacharparenleft}{\kern0pt}{\isachardoublequoteopen}{\isacharparenleft}{\kern0pt}{\isacharunderscore}{\kern0pt}{\isacharparenright}{\kern0pt}{\isachardot}{\kern0pt}oclIsKindOf{\isacharprime}{\kern0pt}{\isacharparenleft}{\kern0pt}BrakeHose{\isacharprime}{\kern0pt}{\isacharparenright}{\kern0pt}{\isachardoublequoteclose}{\isacharparenright}{\kern0pt}}%
\SNIP{consts:OclIsKindOfBrakeDisk-0}{%
\setisabellecontext{Brake{\isacharunderscore}{\kern0pt}System}%
\isakeywordONE{consts}\isamarkupfalse%
\ OclIsKindOf\isactrlsub B\isactrlsub r\isactrlsub a\isactrlsub k\isactrlsub e\isactrlsub D\isactrlsub i\isactrlsub s\isactrlsub k\ {\isacharcolon}{\kern0pt}{\isacharcolon}{\kern0pt}\ {\isachardoublequoteopen}{\isacharprime}{\kern0pt}{\isasymalpha}\ {\isasymRightarrow}\ Boolean{\isachardoublequoteclose}\ {\isacharparenleft}{\kern0pt}{\isachardoublequoteopen}{\isacharparenleft}{\kern0pt}{\isacharunderscore}{\kern0pt}{\isacharparenright}{\kern0pt}{\isachardot}{\kern0pt}oclIsKindOf{\isacharprime}{\kern0pt}{\isacharparenleft}{\kern0pt}BrakeDisk{\isacharprime}{\kern0pt}{\isacharparenright}{\kern0pt}{\isachardoublequoteclose}{\isacharparenright}{\kern0pt}}%
\SNIP{consts:OclIsKindOfBrakePad-0}{%
\setisabellecontext{Brake{\isacharunderscore}{\kern0pt}System}%
\isakeywordONE{consts}\isamarkupfalse%
\ OclIsKindOf\isactrlsub B\isactrlsub r\isactrlsub a\isactrlsub k\isactrlsub e\isactrlsub P\isactrlsub a\isactrlsub d\ {\isacharcolon}{\kern0pt}{\isacharcolon}{\kern0pt}\ {\isachardoublequoteopen}{\isacharprime}{\kern0pt}{\isasymalpha}\ {\isasymRightarrow}\ Boolean{\isachardoublequoteclose}\ {\isacharparenleft}{\kern0pt}{\isachardoublequoteopen}{\isacharparenleft}{\kern0pt}{\isacharunderscore}{\kern0pt}{\isacharparenright}{\kern0pt}{\isachardot}{\kern0pt}oclIsKindOf{\isacharprime}{\kern0pt}{\isacharparenleft}{\kern0pt}BrakePad{\isacharprime}{\kern0pt}{\isacharparenright}{\kern0pt}{\isachardoublequoteclose}{\isacharparenright}{\kern0pt}}%
\SNIP{consts:OclIsKindOfCAD-Model-0}{%
\setisabellecontext{Brake{\isacharunderscore}{\kern0pt}System}%
\isakeywordONE{consts}\isamarkupfalse%
\ OclIsKindOf\isactrlsub C\isactrlsub A\isactrlsub D\isactrlsub {\isacharunderscore}{\kern0pt}\isactrlsub M\isactrlsub o\isactrlsub d\isactrlsub e\isactrlsub l\ {\isacharcolon}{\kern0pt}{\isacharcolon}{\kern0pt}\ {\isachardoublequoteopen}{\isacharprime}{\kern0pt}{\isasymalpha}\ {\isasymRightarrow}\ Boolean{\isachardoublequoteclose}\ {\isacharparenleft}{\kern0pt}{\isachardoublequoteopen}{\isacharparenleft}{\kern0pt}{\isacharunderscore}{\kern0pt}{\isacharparenright}{\kern0pt}{\isachardot}{\kern0pt}oclIsKindOf{\isacharprime}{\kern0pt}{\isacharparenleft}{\kern0pt}CAD{\isacharprime}{\kern0pt}{\isacharunderscore}{\kern0pt}Model{\isacharprime}{\kern0pt}{\isacharparenright}{\kern0pt}{\isachardoublequoteclose}{\isacharparenright}{\kern0pt}}%
\SNIP{consts:OclIsKindOfNamespace-0}{%
\setisabellecontext{Brake{\isacharunderscore}{\kern0pt}System}%
\isakeywordONE{consts}\isamarkupfalse%
\ OclIsKindOf\isactrlsub N\isactrlsub a\isactrlsub m\isactrlsub e\isactrlsub s\isactrlsub p\isactrlsub a\isactrlsub c\isactrlsub e\ {\isacharcolon}{\kern0pt}{\isacharcolon}{\kern0pt}\ {\isachardoublequoteopen}{\isacharprime}{\kern0pt}{\isasymalpha}\ {\isasymRightarrow}\ Boolean{\isachardoublequoteclose}\ {\isacharparenleft}{\kern0pt}{\isachardoublequoteopen}{\isacharparenleft}{\kern0pt}{\isacharunderscore}{\kern0pt}{\isacharparenright}{\kern0pt}{\isachardot}{\kern0pt}oclIsKindOf{\isacharprime}{\kern0pt}{\isacharparenleft}{\kern0pt}Namespace{\isacharprime}{\kern0pt}{\isacharparenright}{\kern0pt}{\isachardoublequoteclose}{\isacharparenright}{\kern0pt}}%
\SNIP{consts:OclIsKindOfParameter-0}{%
\setisabellecontext{Brake{\isacharunderscore}{\kern0pt}System}%
\isakeywordONE{consts}\isamarkupfalse%
\ OclIsKindOf\isactrlsub P\isactrlsub a\isactrlsub r\isactrlsub a\isactrlsub m\isactrlsub e\isactrlsub t\isactrlsub e\isactrlsub r\ {\isacharcolon}{\kern0pt}{\isacharcolon}{\kern0pt}\ {\isachardoublequoteopen}{\isacharprime}{\kern0pt}{\isasymalpha}\ {\isasymRightarrow}\ Boolean{\isachardoublequoteclose}\ {\isacharparenleft}{\kern0pt}{\isachardoublequoteopen}{\isacharparenleft}{\kern0pt}{\isacharunderscore}{\kern0pt}{\isacharparenright}{\kern0pt}{\isachardot}{\kern0pt}oclIsKindOf{\isacharprime}{\kern0pt}{\isacharparenleft}{\kern0pt}Parameter{\isacharprime}{\kern0pt}{\isacharparenright}{\kern0pt}{\isachardoublequoteclose}{\isacharparenright}{\kern0pt}}%
\SNIP{consts:OclIsKindOfNumericParameter-0}{%
\setisabellecontext{Brake{\isacharunderscore}{\kern0pt}System}%
\isakeywordONE{consts}\isamarkupfalse%
\ OclIsKindOf\isactrlsub N\isactrlsub u\isactrlsub m\isactrlsub e\isactrlsub r\isactrlsub i\isactrlsub c\isactrlsub P\isactrlsub a\isactrlsub r\isactrlsub a\isactrlsub m\isactrlsub e\isactrlsub t\isactrlsub e\isactrlsub r\ {\isacharcolon}{\kern0pt}{\isacharcolon}{\kern0pt}\ {\isachardoublequoteopen}{\isacharprime}{\kern0pt}{\isasymalpha}\ {\isasymRightarrow}\ Boolean{\isachardoublequoteclose}\ {\isacharparenleft}{\kern0pt}{\isachardoublequoteopen}{\isacharparenleft}{\kern0pt}{\isacharunderscore}{\kern0pt}{\isacharparenright}{\kern0pt}{\isachardot}{\kern0pt}oclIsKindOf{\isacharprime}{\kern0pt}{\isacharparenleft}{\kern0pt}NumericParameter{\isacharprime}{\kern0pt}{\isacharparenright}{\kern0pt}{\isachardoublequoteclose}{\isacharparenright}{\kern0pt}}%
\SNIP{consts:OclIsKindOfStringParameter-0}{%
\setisabellecontext{Brake{\isacharunderscore}{\kern0pt}System}%
\isakeywordONE{consts}\isamarkupfalse%
\ OclIsKindOf\isactrlsub S\isactrlsub t\isactrlsub r\isactrlsub i\isactrlsub n\isactrlsub g\isactrlsub P\isactrlsub a\isactrlsub r\isactrlsub a\isactrlsub m\isactrlsub e\isactrlsub t\isactrlsub e\isactrlsub r\ {\isacharcolon}{\kern0pt}{\isacharcolon}{\kern0pt}\ {\isachardoublequoteopen}{\isacharprime}{\kern0pt}{\isasymalpha}\ {\isasymRightarrow}\ Boolean{\isachardoublequoteclose}\ {\isacharparenleft}{\kern0pt}{\isachardoublequoteopen}{\isacharparenleft}{\kern0pt}{\isacharunderscore}{\kern0pt}{\isacharparenright}{\kern0pt}{\isachardot}{\kern0pt}oclIsKindOf{\isacharprime}{\kern0pt}{\isacharparenleft}{\kern0pt}StringParameter{\isacharprime}{\kern0pt}{\isacharparenright}{\kern0pt}{\isachardoublequoteclose}{\isacharparenright}{\kern0pt}}%
\SNIP{consts:OclIsKindOfBooleanParameter-0}{%
\setisabellecontext{Brake{\isacharunderscore}{\kern0pt}System}%
\isakeywordONE{consts}\isamarkupfalse%
\ OclIsKindOf\isactrlsub B\isactrlsub o\isactrlsub o\isactrlsub l\isactrlsub e\isactrlsub a\isactrlsub n\isactrlsub P\isactrlsub a\isactrlsub r\isactrlsub a\isactrlsub m\isactrlsub e\isactrlsub t\isactrlsub e\isactrlsub r\ {\isacharcolon}{\kern0pt}{\isacharcolon}{\kern0pt}\ {\isachardoublequoteopen}{\isacharprime}{\kern0pt}{\isasymalpha}\ {\isasymRightarrow}\ Boolean{\isachardoublequoteclose}\ {\isacharparenleft}{\kern0pt}{\isachardoublequoteopen}{\isacharparenleft}{\kern0pt}{\isacharunderscore}{\kern0pt}{\isacharparenright}{\kern0pt}{\isachardot}{\kern0pt}oclIsKindOf{\isacharprime}{\kern0pt}{\isacharparenleft}{\kern0pt}BooleanParameter{\isacharprime}{\kern0pt}{\isacharparenright}{\kern0pt}{\isachardoublequoteclose}{\isacharparenright}{\kern0pt}}%
\SNIP{overloading:OclIsKindOfBrakeSystem-0}{%
\setisabellecontext{Brake{\isacharunderscore}{\kern0pt}System}%
\isakeywordONE{overloading}\isamarkupfalse%
\ OclIsKindOf\isactrlsub B\isactrlsub r\isactrlsub a\isactrlsub k\isactrlsub e\isactrlsub S\isactrlsub y\isactrlsub s\isactrlsub t\isactrlsub e\isactrlsub m\ {\isasymequiv}\ {\isachardoublequoteopen}OclIsKindOf\isactrlsub B\isactrlsub r\isactrlsub a\isactrlsub k\isactrlsub e\isactrlsub S\isactrlsub y\isactrlsub s\isactrlsub t\isactrlsub e\isactrlsub m\ {\isacharcolon}{\kern0pt}{\isacharcolon}{\kern0pt}\isanewline}%
\SNIP{overloading:OclIsKindOfBrakeSystem-1}{%
\ \ BrakeSystem\ {\isasymRightarrow}\ Boolean{\isachardoublequoteclose}\isanewline}%
\SNIP{overloading:OclIsKindOfBrakeSystem-2}{%
\isakeywordTWO{begin}}%
\SNIP{definition:OclIsKindOfBrakeSystem-BrakeSystem-0}{%
\setisabellecontext{Brake{\isacharunderscore}{\kern0pt}System}%
\isakeywordONE{definition}\isamarkupfalse%
\ OclIsKindOf\isactrlsub B\isactrlsub r\isactrlsub a\isactrlsub k\isactrlsub e\isactrlsub S\isactrlsub y\isactrlsub s\isactrlsub t\isactrlsub e\isactrlsub m{\isacharunderscore}{\kern0pt}BrakeSystem{\isacharbrackleft}{\kern0pt}code{\isacharunderscore}{\kern0pt}unfold{\isacharbrackright}{\kern0pt}{\isacharcolon}{\kern0pt}\isanewline}%
\SNIP{definition:OclIsKindOfBrakeSystem-BrakeSystem-1}{%
\ \ \ \ \ \ {\isachardoublequoteopen}{\isacharparenleft}{\kern0pt}X{\isacharcolon}{\kern0pt}{\isacharcolon}{\kern0pt}BrakeSystem{\isacharparenright}{\kern0pt}\ {\isachardot}{\kern0pt}oclIsKindOf{\isacharparenleft}{\kern0pt}BrakeSystem{\isacharparenright}{\kern0pt}\ {\isasymequiv}\ {\isacharparenleft}{\kern0pt}{\isasymlambda}\ {\isasymtau}\ {\isacharcolon}{\kern0pt}{\isacharcolon}{\kern0pt}\ {\isacharparenleft}{\kern0pt}{\isasymAA}\ st{\isacharparenright}{\kern0pt}{\isachardot}{\kern0pt}\isanewline}%
\SNIP{definition:OclIsKindOfBrakeSystem-BrakeSystem-2}{%
\ \ \ \ \ \ \ \ \ \ \ \ case\ X\ {\isasymtau}\ of\isanewline}%
\SNIP{definition:OclIsKindOfBrakeSystem-BrakeSystem-3}{%
\ \ \ \ \ \ \ \ \ \ \ \ \ \ {\isasymbottom}\ {\isasymRightarrow}\ invalid\ {\isasymtau}\ {\isacharbar}{\kern0pt}\isanewline}%
\SNIP{definition:OclIsKindOfBrakeSystem-BrakeSystem-4}{%
\ \ \ \ \ \ \ \ \ \ \ \ \ \ {\isacharunderscore}{\kern0pt}\ {\isasymRightarrow}\ true\ {\isasymtau}{\isacharparenright}{\kern0pt}{\isachardoublequoteclose}}%
\SNIP{end:8dea1c-0}{%
\setisabellecontext{Brake{\isacharunderscore}{\kern0pt}System}%
\isakeywordTWO{end}\isamarkupfalse%
}%
\SNIP{overloading:OclIsKindOfBrakeComponent-0}{%
\setisabellecontext{Brake{\isacharunderscore}{\kern0pt}System}%
\isakeywordONE{overloading}\isamarkupfalse%
\ OclIsKindOf\isactrlsub B\isactrlsub r\isactrlsub a\isactrlsub k\isactrlsub e\isactrlsub C\isactrlsub o\isactrlsub m\isactrlsub p\isactrlsub o\isactrlsub n\isactrlsub e\isactrlsub n\isactrlsub t\ {\isasymequiv}\ {\isachardoublequoteopen}OclIsKindOf\isactrlsub B\isactrlsub r\isactrlsub a\isactrlsub k\isactrlsub e\isactrlsub C\isactrlsub o\isactrlsub m\isactrlsub p\isactrlsub o\isactrlsub n\isactrlsub e\isactrlsub n\isactrlsub t\ {\isacharcolon}{\kern0pt}{\isacharcolon}{\kern0pt}\isanewline}%
\SNIP{overloading:OclIsKindOfBrakeComponent-1}{%
\ \ BrakeComponent\ {\isasymRightarrow}\ Boolean{\isachardoublequoteclose}\isanewline}%
\SNIP{overloading:OclIsKindOfBrakeComponent-2}{%
\isakeywordTWO{begin}}%
\SNIP{definition:OclIsKindOfBrakeComponent-BrakeComponent-0}{%
\setisabellecontext{Brake{\isacharunderscore}{\kern0pt}System}%
\isakeywordONE{definition}\isamarkupfalse%
\ OclIsKindOf\isactrlsub B\isactrlsub r\isactrlsub a\isactrlsub k\isactrlsub e\isactrlsub C\isactrlsub o\isactrlsub m\isactrlsub p\isactrlsub o\isactrlsub n\isactrlsub e\isactrlsub n\isactrlsub t{\isacharunderscore}{\kern0pt}BrakeComponent{\isacharbrackleft}{\kern0pt}code{\isacharunderscore}{\kern0pt}unfold{\isacharbrackright}{\kern0pt}{\isacharcolon}{\kern0pt}\isanewline}%
\SNIP{definition:OclIsKindOfBrakeComponent-BrakeComponent-1}{%
\ \ \ \ \ \ {\isachardoublequoteopen}{\isacharparenleft}{\kern0pt}X{\isacharcolon}{\kern0pt}{\isacharcolon}{\kern0pt}BrakeComponent{\isacharparenright}{\kern0pt}\ {\isachardot}{\kern0pt}oclIsKindOf{\isacharparenleft}{\kern0pt}BrakeComponent{\isacharparenright}{\kern0pt}\ {\isasymequiv}\ {\isacharparenleft}{\kern0pt}{\isasymlambda}\ {\isasymtau}\ {\isacharcolon}{\kern0pt}{\isacharcolon}{\kern0pt}\ {\isacharparenleft}{\kern0pt}{\isasymAA}\ st{\isacharparenright}{\kern0pt}{\isachardot}{\kern0pt}\isanewline}%
\SNIP{definition:OclIsKindOfBrakeComponent-BrakeComponent-2}{%
\ \ \ \ \ \ \ \ \ \ \ \ case\ X\ {\isasymtau}\ of\isanewline}%
\SNIP{definition:OclIsKindOfBrakeComponent-BrakeComponent-3}{%
\ \ \ \ \ \ \ \ \ \ \ \ \ \ {\isasymbottom}\ {\isasymRightarrow}\ invalid\ {\isasymtau}\ {\isacharbar}{\kern0pt}\isanewline}%
\SNIP{definition:OclIsKindOfBrakeComponent-BrakeComponent-4}{%
\ \ \ \ \ \ \ \ \ \ \ \ \ \ {\isacharunderscore}{\kern0pt}\ {\isasymRightarrow}\ true\ {\isasymtau}{\isacharparenright}{\kern0pt}{\isachardoublequoteclose}}%
\SNIP{end:8dea1c-0}{%
\setisabellecontext{Brake{\isacharunderscore}{\kern0pt}System}%
\isakeywordTWO{end}\isamarkupfalse%
}%
\SNIP{overloading:OclIsKindOfBrakeComponent-0}{%
\setisabellecontext{Brake{\isacharunderscore}{\kern0pt}System}%
\isakeywordONE{overloading}\isamarkupfalse%
\ OclIsKindOf\isactrlsub B\isactrlsub r\isactrlsub a\isactrlsub k\isactrlsub e\isactrlsub C\isactrlsub o\isactrlsub m\isactrlsub p\isactrlsub o\isactrlsub n\isactrlsub e\isactrlsub n\isactrlsub t\ {\isasymequiv}\ {\isachardoublequoteopen}OclIsKindOf\isactrlsub B\isactrlsub r\isactrlsub a\isactrlsub k\isactrlsub e\isactrlsub C\isactrlsub o\isactrlsub m\isactrlsub p\isactrlsub o\isactrlsub n\isactrlsub e\isactrlsub n\isactrlsub t\ {\isacharcolon}{\kern0pt}{\isacharcolon}{\kern0pt}\isanewline}%
\SNIP{overloading:OclIsKindOfBrakeComponent-1}{%
\ \ ABSSensor\ {\isasymRightarrow}\ Boolean{\isachardoublequoteclose}\isanewline}%
\SNIP{overloading:OclIsKindOfBrakeComponent-2}{%
\isakeywordTWO{begin}}%
\SNIP{definition:OclIsKindOfBrakeComponent-ABSSensor-0}{%
\setisabellecontext{Brake{\isacharunderscore}{\kern0pt}System}%
\isakeywordONE{definition}\isamarkupfalse%
\ OclIsKindOf\isactrlsub B\isactrlsub r\isactrlsub a\isactrlsub k\isactrlsub e\isactrlsub C\isactrlsub o\isactrlsub m\isactrlsub p\isactrlsub o\isactrlsub n\isactrlsub e\isactrlsub n\isactrlsub t{\isacharunderscore}{\kern0pt}ABSSensor{\isacharbrackleft}{\kern0pt}code{\isacharunderscore}{\kern0pt}unfold{\isacharbrackright}{\kern0pt}{\isacharcolon}{\kern0pt}\isanewline}%
\SNIP{definition:OclIsKindOfBrakeComponent-ABSSensor-1}{%
\ \ \ \ \ \ {\isachardoublequoteopen}{\isacharparenleft}{\kern0pt}X{\isacharcolon}{\kern0pt}{\isacharcolon}{\kern0pt}ABSSensor{\isacharparenright}{\kern0pt}\ {\isachardot}{\kern0pt}oclIsKindOf{\isacharparenleft}{\kern0pt}BrakeComponent{\isacharparenright}{\kern0pt}\ {\isasymequiv}\ {\isacharparenleft}{\kern0pt}{\isasymlambda}\ {\isasymtau}\ {\isacharcolon}{\kern0pt}{\isacharcolon}{\kern0pt}\ {\isacharparenleft}{\kern0pt}{\isasymAA}\ st{\isacharparenright}{\kern0pt}{\isachardot}{\kern0pt}\isanewline}%
\SNIP{definition:OclIsKindOfBrakeComponent-ABSSensor-2}{%
\ \ \ \ \ \ \ \ \ \ \ \ case\ X\ {\isasymtau}\ of\isanewline}%
\SNIP{definition:OclIsKindOfBrakeComponent-ABSSensor-3}{%
\ \ \ \ \ \ \ \ \ \ \ \ \ \ {\isasymbottom}\ {\isasymRightarrow}\ invalid\ {\isasymtau}\ {\isacharbar}{\kern0pt}\isanewline}%
\SNIP{definition:OclIsKindOfBrakeComponent-ABSSensor-4}{%
\ \ \ \ \ \ \ \ \ \ \ \ \ \ {\isacharunderscore}{\kern0pt}\ {\isasymRightarrow}\ true\ {\isasymtau}{\isacharparenright}{\kern0pt}{\isachardoublequoteclose}}%
\SNIP{end:8dea1c-0}{%
\setisabellecontext{Brake{\isacharunderscore}{\kern0pt}System}%
\isakeywordTWO{end}\isamarkupfalse%
}%
\SNIP{overloading:OclIsKindOfBrakeComponent-0}{%
\setisabellecontext{Brake{\isacharunderscore}{\kern0pt}System}%
\isakeywordONE{overloading}\isamarkupfalse%
\ OclIsKindOf\isactrlsub B\isactrlsub r\isactrlsub a\isactrlsub k\isactrlsub e\isactrlsub C\isactrlsub o\isactrlsub m\isactrlsub p\isactrlsub o\isactrlsub n\isactrlsub e\isactrlsub n\isactrlsub t\ {\isasymequiv}\ {\isachardoublequoteopen}OclIsKindOf\isactrlsub B\isactrlsub r\isactrlsub a\isactrlsub k\isactrlsub e\isactrlsub C\isactrlsub o\isactrlsub m\isactrlsub p\isactrlsub o\isactrlsub n\isactrlsub e\isactrlsub n\isactrlsub t\ {\isacharcolon}{\kern0pt}{\isacharcolon}{\kern0pt}\isanewline}%
\SNIP{overloading:OclIsKindOfBrakeComponent-1}{%
\ \ BrakeCaliper\ {\isasymRightarrow}\ Boolean{\isachardoublequoteclose}\isanewline}%
\SNIP{overloading:OclIsKindOfBrakeComponent-2}{%
\isakeywordTWO{begin}}%
\SNIP{definition:OclIsKindOfBrakeComponent-BrakeCaliper-0}{%
\setisabellecontext{Brake{\isacharunderscore}{\kern0pt}System}%
\isakeywordONE{definition}\isamarkupfalse%
\ OclIsKindOf\isactrlsub B\isactrlsub r\isactrlsub a\isactrlsub k\isactrlsub e\isactrlsub C\isactrlsub o\isactrlsub m\isactrlsub p\isactrlsub o\isactrlsub n\isactrlsub e\isactrlsub n\isactrlsub t{\isacharunderscore}{\kern0pt}BrakeCaliper{\isacharbrackleft}{\kern0pt}code{\isacharunderscore}{\kern0pt}unfold{\isacharbrackright}{\kern0pt}{\isacharcolon}{\kern0pt}\isanewline}%
\SNIP{definition:OclIsKindOfBrakeComponent-BrakeCaliper-1}{%
\ \ \ \ \ \ {\isachardoublequoteopen}{\isacharparenleft}{\kern0pt}X{\isacharcolon}{\kern0pt}{\isacharcolon}{\kern0pt}BrakeCaliper{\isacharparenright}{\kern0pt}\ {\isachardot}{\kern0pt}oclIsKindOf{\isacharparenleft}{\kern0pt}BrakeComponent{\isacharparenright}{\kern0pt}\ {\isasymequiv}\ {\isacharparenleft}{\kern0pt}{\isasymlambda}\ {\isasymtau}\ {\isacharcolon}{\kern0pt}{\isacharcolon}{\kern0pt}\ {\isacharparenleft}{\kern0pt}{\isasymAA}\ st{\isacharparenright}{\kern0pt}{\isachardot}{\kern0pt}\isanewline}%
\SNIP{definition:OclIsKindOfBrakeComponent-BrakeCaliper-2}{%
\ \ \ \ \ \ \ \ \ \ \ \ case\ X\ {\isasymtau}\ of\isanewline}%
\SNIP{definition:OclIsKindOfBrakeComponent-BrakeCaliper-3}{%
\ \ \ \ \ \ \ \ \ \ \ \ \ \ {\isasymbottom}\ {\isasymRightarrow}\ invalid\ {\isasymtau}\ {\isacharbar}{\kern0pt}\isanewline}%
\SNIP{definition:OclIsKindOfBrakeComponent-BrakeCaliper-4}{%
\ \ \ \ \ \ \ \ \ \ \ \ \ \ {\isacharunderscore}{\kern0pt}\ {\isasymRightarrow}\ true\ {\isasymtau}{\isacharparenright}{\kern0pt}{\isachardoublequoteclose}}%
\SNIP{end:8dea1c-0}{%
\setisabellecontext{Brake{\isacharunderscore}{\kern0pt}System}%
\isakeywordTWO{end}\isamarkupfalse%
}%
\SNIP{overloading:OclIsKindOfBrakeComponent-0}{%
\setisabellecontext{Brake{\isacharunderscore}{\kern0pt}System}%
\isakeywordONE{overloading}\isamarkupfalse%
\ OclIsKindOf\isactrlsub B\isactrlsub r\isactrlsub a\isactrlsub k\isactrlsub e\isactrlsub C\isactrlsub o\isactrlsub m\isactrlsub p\isactrlsub o\isactrlsub n\isactrlsub e\isactrlsub n\isactrlsub t\ {\isasymequiv}\ {\isachardoublequoteopen}OclIsKindOf\isactrlsub B\isactrlsub r\isactrlsub a\isactrlsub k\isactrlsub e\isactrlsub C\isactrlsub o\isactrlsub m\isactrlsub p\isactrlsub o\isactrlsub n\isactrlsub e\isactrlsub n\isactrlsub t\ {\isacharcolon}{\kern0pt}{\isacharcolon}{\kern0pt}\isanewline}%
\SNIP{overloading:OclIsKindOfBrakeComponent-1}{%
\ \ BrakeHose\ {\isasymRightarrow}\ Boolean{\isachardoublequoteclose}\isanewline}%
\SNIP{overloading:OclIsKindOfBrakeComponent-2}{%
\isakeywordTWO{begin}}%
\SNIP{definition:OclIsKindOfBrakeComponent-BrakeHose-0}{%
\setisabellecontext{Brake{\isacharunderscore}{\kern0pt}System}%
\isakeywordONE{definition}\isamarkupfalse%
\ OclIsKindOf\isactrlsub B\isactrlsub r\isactrlsub a\isactrlsub k\isactrlsub e\isactrlsub C\isactrlsub o\isactrlsub m\isactrlsub p\isactrlsub o\isactrlsub n\isactrlsub e\isactrlsub n\isactrlsub t{\isacharunderscore}{\kern0pt}BrakeHose{\isacharbrackleft}{\kern0pt}code{\isacharunderscore}{\kern0pt}unfold{\isacharbrackright}{\kern0pt}{\isacharcolon}{\kern0pt}\isanewline}%
\SNIP{definition:OclIsKindOfBrakeComponent-BrakeHose-1}{%
\ \ \ \ \ \ {\isachardoublequoteopen}{\isacharparenleft}{\kern0pt}X{\isacharcolon}{\kern0pt}{\isacharcolon}{\kern0pt}BrakeHose{\isacharparenright}{\kern0pt}\ {\isachardot}{\kern0pt}oclIsKindOf{\isacharparenleft}{\kern0pt}BrakeComponent{\isacharparenright}{\kern0pt}\ {\isasymequiv}\ {\isacharparenleft}{\kern0pt}{\isasymlambda}\ {\isasymtau}\ {\isacharcolon}{\kern0pt}{\isacharcolon}{\kern0pt}\ {\isacharparenleft}{\kern0pt}{\isasymAA}\ st{\isacharparenright}{\kern0pt}{\isachardot}{\kern0pt}\isanewline}%
\SNIP{definition:OclIsKindOfBrakeComponent-BrakeHose-2}{%
\ \ \ \ \ \ \ \ \ \ \ \ case\ X\ {\isasymtau}\ of\isanewline}%
\SNIP{definition:OclIsKindOfBrakeComponent-BrakeHose-3}{%
\ \ \ \ \ \ \ \ \ \ \ \ \ \ {\isasymbottom}\ {\isasymRightarrow}\ invalid\ {\isasymtau}\ {\isacharbar}{\kern0pt}\isanewline}%
\SNIP{definition:OclIsKindOfBrakeComponent-BrakeHose-4}{%
\ \ \ \ \ \ \ \ \ \ \ \ \ \ {\isacharunderscore}{\kern0pt}\ {\isasymRightarrow}\ true\ {\isasymtau}{\isacharparenright}{\kern0pt}{\isachardoublequoteclose}}%
\SNIP{end:8dea1c-0}{%
\setisabellecontext{Brake{\isacharunderscore}{\kern0pt}System}%
\isakeywordTWO{end}\isamarkupfalse%
}%
\SNIP{overloading:OclIsKindOfBrakeComponent-0}{%
\setisabellecontext{Brake{\isacharunderscore}{\kern0pt}System}%
\isakeywordONE{overloading}\isamarkupfalse%
\ OclIsKindOf\isactrlsub B\isactrlsub r\isactrlsub a\isactrlsub k\isactrlsub e\isactrlsub C\isactrlsub o\isactrlsub m\isactrlsub p\isactrlsub o\isactrlsub n\isactrlsub e\isactrlsub n\isactrlsub t\ {\isasymequiv}\ {\isachardoublequoteopen}OclIsKindOf\isactrlsub B\isactrlsub r\isactrlsub a\isactrlsub k\isactrlsub e\isactrlsub C\isactrlsub o\isactrlsub m\isactrlsub p\isactrlsub o\isactrlsub n\isactrlsub e\isactrlsub n\isactrlsub t\ {\isacharcolon}{\kern0pt}{\isacharcolon}{\kern0pt}\isanewline}%
\SNIP{overloading:OclIsKindOfBrakeComponent-1}{%
\ \ BrakeDisk\ {\isasymRightarrow}\ Boolean{\isachardoublequoteclose}\isanewline}%
\SNIP{overloading:OclIsKindOfBrakeComponent-2}{%
\isakeywordTWO{begin}}%
\SNIP{definition:OclIsKindOfBrakeComponent-BrakeDisk-0}{%
\setisabellecontext{Brake{\isacharunderscore}{\kern0pt}System}%
\isakeywordONE{definition}\isamarkupfalse%
\ OclIsKindOf\isactrlsub B\isactrlsub r\isactrlsub a\isactrlsub k\isactrlsub e\isactrlsub C\isactrlsub o\isactrlsub m\isactrlsub p\isactrlsub o\isactrlsub n\isactrlsub e\isactrlsub n\isactrlsub t{\isacharunderscore}{\kern0pt}BrakeDisk{\isacharbrackleft}{\kern0pt}code{\isacharunderscore}{\kern0pt}unfold{\isacharbrackright}{\kern0pt}{\isacharcolon}{\kern0pt}\isanewline}%
\SNIP{definition:OclIsKindOfBrakeComponent-BrakeDisk-1}{%
\ \ \ \ \ \ {\isachardoublequoteopen}{\isacharparenleft}{\kern0pt}X{\isacharcolon}{\kern0pt}{\isacharcolon}{\kern0pt}BrakeDisk{\isacharparenright}{\kern0pt}\ {\isachardot}{\kern0pt}oclIsKindOf{\isacharparenleft}{\kern0pt}BrakeComponent{\isacharparenright}{\kern0pt}\ {\isasymequiv}\ {\isacharparenleft}{\kern0pt}{\isasymlambda}\ {\isasymtau}\ {\isacharcolon}{\kern0pt}{\isacharcolon}{\kern0pt}\ {\isacharparenleft}{\kern0pt}{\isasymAA}\ st{\isacharparenright}{\kern0pt}{\isachardot}{\kern0pt}\isanewline}%
\SNIP{definition:OclIsKindOfBrakeComponent-BrakeDisk-2}{%
\ \ \ \ \ \ \ \ \ \ \ \ case\ X\ {\isasymtau}\ of\isanewline}%
\SNIP{definition:OclIsKindOfBrakeComponent-BrakeDisk-3}{%
\ \ \ \ \ \ \ \ \ \ \ \ \ \ {\isasymbottom}\ {\isasymRightarrow}\ invalid\ {\isasymtau}\ {\isacharbar}{\kern0pt}\isanewline}%
\SNIP{definition:OclIsKindOfBrakeComponent-BrakeDisk-4}{%
\ \ \ \ \ \ \ \ \ \ \ \ \ \ {\isacharunderscore}{\kern0pt}\ {\isasymRightarrow}\ true\ {\isasymtau}{\isacharparenright}{\kern0pt}{\isachardoublequoteclose}}%
\SNIP{end:8dea1c-0}{%
\setisabellecontext{Brake{\isacharunderscore}{\kern0pt}System}%
\isakeywordTWO{end}\isamarkupfalse%
}%
\SNIP{overloading:OclIsKindOfBrakeComponent-0}{%
\setisabellecontext{Brake{\isacharunderscore}{\kern0pt}System}%
\isakeywordONE{overloading}\isamarkupfalse%
\ OclIsKindOf\isactrlsub B\isactrlsub r\isactrlsub a\isactrlsub k\isactrlsub e\isactrlsub C\isactrlsub o\isactrlsub m\isactrlsub p\isactrlsub o\isactrlsub n\isactrlsub e\isactrlsub n\isactrlsub t\ {\isasymequiv}\ {\isachardoublequoteopen}OclIsKindOf\isactrlsub B\isactrlsub r\isactrlsub a\isactrlsub k\isactrlsub e\isactrlsub C\isactrlsub o\isactrlsub m\isactrlsub p\isactrlsub o\isactrlsub n\isactrlsub e\isactrlsub n\isactrlsub t\ {\isacharcolon}{\kern0pt}{\isacharcolon}{\kern0pt}\isanewline}%
\SNIP{overloading:OclIsKindOfBrakeComponent-1}{%
\ \ BrakePad\ {\isasymRightarrow}\ Boolean{\isachardoublequoteclose}\isanewline}%
\SNIP{overloading:OclIsKindOfBrakeComponent-2}{%
\isakeywordTWO{begin}}%
\SNIP{definition:OclIsKindOfBrakeComponent-BrakePad-0}{%
\setisabellecontext{Brake{\isacharunderscore}{\kern0pt}System}%
\isakeywordONE{definition}\isamarkupfalse%
\ OclIsKindOf\isactrlsub B\isactrlsub r\isactrlsub a\isactrlsub k\isactrlsub e\isactrlsub C\isactrlsub o\isactrlsub m\isactrlsub p\isactrlsub o\isactrlsub n\isactrlsub e\isactrlsub n\isactrlsub t{\isacharunderscore}{\kern0pt}BrakePad{\isacharbrackleft}{\kern0pt}code{\isacharunderscore}{\kern0pt}unfold{\isacharbrackright}{\kern0pt}{\isacharcolon}{\kern0pt}\isanewline}%
\SNIP{definition:OclIsKindOfBrakeComponent-BrakePad-1}{%
\ \ \ \ \ \ {\isachardoublequoteopen}{\isacharparenleft}{\kern0pt}X{\isacharcolon}{\kern0pt}{\isacharcolon}{\kern0pt}BrakePad{\isacharparenright}{\kern0pt}\ {\isachardot}{\kern0pt}oclIsKindOf{\isacharparenleft}{\kern0pt}BrakeComponent{\isacharparenright}{\kern0pt}\ {\isasymequiv}\ {\isacharparenleft}{\kern0pt}{\isasymlambda}\ {\isasymtau}\ {\isacharcolon}{\kern0pt}{\isacharcolon}{\kern0pt}\ {\isacharparenleft}{\kern0pt}{\isasymAA}\ st{\isacharparenright}{\kern0pt}{\isachardot}{\kern0pt}\isanewline}%
\SNIP{definition:OclIsKindOfBrakeComponent-BrakePad-2}{%
\ \ \ \ \ \ \ \ \ \ \ \ case\ X\ {\isasymtau}\ of\isanewline}%
\SNIP{definition:OclIsKindOfBrakeComponent-BrakePad-3}{%
\ \ \ \ \ \ \ \ \ \ \ \ \ \ {\isasymbottom}\ {\isasymRightarrow}\ invalid\ {\isasymtau}\ {\isacharbar}{\kern0pt}\isanewline}%
\SNIP{definition:OclIsKindOfBrakeComponent-BrakePad-4}{%
\ \ \ \ \ \ \ \ \ \ \ \ \ \ {\isacharunderscore}{\kern0pt}\ {\isasymRightarrow}\ true\ {\isasymtau}{\isacharparenright}{\kern0pt}{\isachardoublequoteclose}}%
\SNIP{end:8dea1c-0}{%
\setisabellecontext{Brake{\isacharunderscore}{\kern0pt}System}%
\isakeywordTWO{end}\isamarkupfalse%
}%
\SNIP{overloading:OclIsKindOfABSSensor-0}{%
\setisabellecontext{Brake{\isacharunderscore}{\kern0pt}System}%
\isakeywordONE{overloading}\isamarkupfalse%
\ OclIsKindOf\isactrlsub A\isactrlsub B\isactrlsub S\isactrlsub S\isactrlsub e\isactrlsub n\isactrlsub s\isactrlsub o\isactrlsub r\ {\isasymequiv}\ {\isachardoublequoteopen}OclIsKindOf\isactrlsub A\isactrlsub B\isactrlsub S\isactrlsub S\isactrlsub e\isactrlsub n\isactrlsub s\isactrlsub o\isactrlsub r\ {\isacharcolon}{\kern0pt}{\isacharcolon}{\kern0pt}\isanewline}%
\SNIP{overloading:OclIsKindOfABSSensor-1}{%
\ \ ABSSensor\ {\isasymRightarrow}\ Boolean{\isachardoublequoteclose}\isanewline}%
\SNIP{overloading:OclIsKindOfABSSensor-2}{%
\isakeywordTWO{begin}}%
\SNIP{definition:OclIsKindOfABSSensor-ABSSensor-0}{%
\setisabellecontext{Brake{\isacharunderscore}{\kern0pt}System}%
\isakeywordONE{definition}\isamarkupfalse%
\ OclIsKindOf\isactrlsub A\isactrlsub B\isactrlsub S\isactrlsub S\isactrlsub e\isactrlsub n\isactrlsub s\isactrlsub o\isactrlsub r{\isacharunderscore}{\kern0pt}ABSSensor{\isacharbrackleft}{\kern0pt}code{\isacharunderscore}{\kern0pt}unfold{\isacharbrackright}{\kern0pt}{\isacharcolon}{\kern0pt}\isanewline}%
\SNIP{definition:OclIsKindOfABSSensor-ABSSensor-1}{%
\ \ \ \ \ \ {\isachardoublequoteopen}{\isacharparenleft}{\kern0pt}X{\isacharcolon}{\kern0pt}{\isacharcolon}{\kern0pt}ABSSensor{\isacharparenright}{\kern0pt}\ {\isachardot}{\kern0pt}oclIsKindOf{\isacharparenleft}{\kern0pt}ABSSensor{\isacharparenright}{\kern0pt}\ {\isasymequiv}\ {\isacharparenleft}{\kern0pt}{\isasymlambda}\ {\isasymtau}\ {\isacharcolon}{\kern0pt}{\isacharcolon}{\kern0pt}\ {\isacharparenleft}{\kern0pt}{\isasymAA}\ st{\isacharparenright}{\kern0pt}{\isachardot}{\kern0pt}\isanewline}%
\SNIP{definition:OclIsKindOfABSSensor-ABSSensor-2}{%
\ \ \ \ \ \ \ \ \ \ \ \ case\ X\ {\isasymtau}\ of\isanewline}%
\SNIP{definition:OclIsKindOfABSSensor-ABSSensor-3}{%
\ \ \ \ \ \ \ \ \ \ \ \ \ \ {\isasymbottom}\ {\isasymRightarrow}\ invalid\ {\isasymtau}\ {\isacharbar}{\kern0pt}\isanewline}%
\SNIP{definition:OclIsKindOfABSSensor-ABSSensor-4}{%
\ \ \ \ \ \ \ \ \ \ \ \ \ \ {\isacharunderscore}{\kern0pt}\ {\isasymRightarrow}\ true\ {\isasymtau}{\isacharparenright}{\kern0pt}{\isachardoublequoteclose}}%
\SNIP{end:8dea1c-0}{%
\setisabellecontext{Brake{\isacharunderscore}{\kern0pt}System}%
\isakeywordTWO{end}\isamarkupfalse%
}%
\SNIP{overloading:OclIsKindOfABSSensor-0}{%
\setisabellecontext{Brake{\isacharunderscore}{\kern0pt}System}%
\isakeywordONE{overloading}\isamarkupfalse%
\ OclIsKindOf\isactrlsub A\isactrlsub B\isactrlsub S\isactrlsub S\isactrlsub e\isactrlsub n\isactrlsub s\isactrlsub o\isactrlsub r\ {\isasymequiv}\ {\isachardoublequoteopen}OclIsKindOf\isactrlsub A\isactrlsub B\isactrlsub S\isactrlsub S\isactrlsub e\isactrlsub n\isactrlsub s\isactrlsub o\isactrlsub r\ {\isacharcolon}{\kern0pt}{\isacharcolon}{\kern0pt}\isanewline}%
\SNIP{overloading:OclIsKindOfABSSensor-1}{%
\ \ BrakeComponent\ {\isasymRightarrow}\ Boolean{\isachardoublequoteclose}\isanewline}%
\SNIP{overloading:OclIsKindOfABSSensor-2}{%
\isakeywordTWO{begin}}%
\SNIP{definition:OclIsKindOffABSSensor-BrakeComponent-0}{%
\setisabellecontext{Brake{\isacharunderscore}{\kern0pt}System}%
\isakeywordONE{definition}\isamarkupfalse%
\ OclIsKindOff\isactrlsub A\isactrlsub B\isactrlsub S\isactrlsub S\isactrlsub e\isactrlsub n\isactrlsub s\isactrlsub o\isactrlsub r{\isacharunderscore}{\kern0pt}BrakeComponent{\isacharbrackleft}{\kern0pt}code{\isacharunderscore}{\kern0pt}unfold{\isacharbrackright}{\kern0pt}{\isacharcolon}{\kern0pt}\isanewline}%
\SNIP{definition:OclIsKindOffABSSensor-BrakeComponent-1}{%
\ \ \ \ \ \ {\isachardoublequoteopen}{\isacharparenleft}{\kern0pt}X{\isacharcolon}{\kern0pt}{\isacharcolon}{\kern0pt}BrakeComponent{\isacharparenright}{\kern0pt}\ {\isachardot}{\kern0pt}oclIsKindOf{\isacharparenleft}{\kern0pt}ABSSensor{\isacharparenright}{\kern0pt}\ {\isasymequiv}\ {\isacharparenleft}{\kern0pt}{\isasymlambda}\ {\isasymtau}\ {\isacharcolon}{\kern0pt}{\isacharcolon}{\kern0pt}\ {\isacharparenleft}{\kern0pt}{\isasymAA}\ st{\isacharparenright}{\kern0pt}{\isachardot}{\kern0pt}\isanewline}%
\SNIP{definition:OclIsKindOffABSSensor-BrakeComponent-2}{%
\ \ \ \ \ \ \ \ \ \ \ \ case\ X\ {\isasymtau}\ of\isanewline}%
\SNIP{definition:OclIsKindOffABSSensor-BrakeComponent-3}{%
\ \ \ \ \ \ \ \ \ \ \ \ \ \ {\isasymbottom}\ {\isasymRightarrow}\ invalid\ {\isasymtau}\ {\isacharbar}{\kern0pt}\isanewline}%
\SNIP{definition:OclIsKindOffABSSensor-BrakeComponent-4}{%
\ \ \ \ \ \ \ \ \ \ \ \ \ \ {\isasymlfloor}{\isasymbottom}{\isasymrfloor}\ {\isasymRightarrow}\ true\ {\isasymtau}\ {\isacharbar}{\kern0pt}\isanewline}%
\SNIP{definition:OclIsKindOffABSSensor-BrakeComponent-5}{%
\ \ \ \ \ \ \ \ \ \ \ \ \ \ {\isasymlfloor}{\isasymlfloor}mk\isactrlsub B\isactrlsub r\isactrlsub a\isactrlsub k\isactrlsub e\isactrlsub C\isactrlsub o\isactrlsub m\isactrlsub p\isactrlsub o\isactrlsub n\isactrlsub e\isactrlsub n\isactrlsub t\ oid\ {\isasymbottom}\ {\isasymbottom}\ {\isasymbottom}\ {\isasymbottom}{\isasymrfloor}{\isasymrfloor}\ {\isasymRightarrow}\ false\ {\isasymtau}\ {\isacharbar}{\kern0pt}\isanewline}%
\SNIP{definition:OclIsKindOffABSSensor-BrakeComponent-6}{%
\ \ \ \ \ \ \ \ \ \ \ \ \ \ {\isasymlfloor}{\isasymlfloor}mk\isactrlsub B\isactrlsub r\isactrlsub a\isactrlsub k\isactrlsub e\isactrlsub C\isactrlsub o\isactrlsub m\isactrlsub p\isactrlsub o\isactrlsub n\isactrlsub e\isactrlsub n\isactrlsub t\ oid\ {\isasymlfloor}{\isacharunderscore}{\kern0pt}{\isasymrfloor}\ {\isacharunderscore}{\kern0pt}\ {\isacharunderscore}{\kern0pt}\ {\isacharunderscore}{\kern0pt}{\isasymrfloor}{\isasymrfloor}\ {\isasymRightarrow}\ true\ {\isasymtau}{\isacharparenright}{\kern0pt}{\isachardoublequoteclose}}%
\SNIP{end:8dea1c-0}{%
\setisabellecontext{Brake{\isacharunderscore}{\kern0pt}System}%
\isakeywordTWO{end}\isamarkupfalse%
}%
\SNIP{overloading:OclIsKindOfBrakeCaliper-0}{%
\setisabellecontext{Brake{\isacharunderscore}{\kern0pt}System}%
\isakeywordONE{overloading}\isamarkupfalse%
\ OclIsKindOf\isactrlsub B\isactrlsub r\isactrlsub a\isactrlsub k\isactrlsub e\isactrlsub C\isactrlsub a\isactrlsub l\isactrlsub i\isactrlsub p\isactrlsub e\isactrlsub r\ {\isasymequiv}\ {\isachardoublequoteopen}OclIsKindOf\isactrlsub B\isactrlsub r\isactrlsub a\isactrlsub k\isactrlsub e\isactrlsub C\isactrlsub a\isactrlsub l\isactrlsub i\isactrlsub p\isactrlsub e\isactrlsub r\ {\isacharcolon}{\kern0pt}{\isacharcolon}{\kern0pt}\isanewline}%
\SNIP{overloading:OclIsKindOfBrakeCaliper-1}{%
\ \ BrakeCaliper\ {\isasymRightarrow}\ Boolean{\isachardoublequoteclose}\isanewline}%
\SNIP{overloading:OclIsKindOfBrakeCaliper-2}{%
\isakeywordTWO{begin}}%
\SNIP{definition:OclIsKindOfBrakeCaliper-BrakeCaliper-0}{%
\setisabellecontext{Brake{\isacharunderscore}{\kern0pt}System}%
\isakeywordONE{definition}\isamarkupfalse%
\ OclIsKindOf\isactrlsub B\isactrlsub r\isactrlsub a\isactrlsub k\isactrlsub e\isactrlsub C\isactrlsub a\isactrlsub l\isactrlsub i\isactrlsub p\isactrlsub e\isactrlsub r{\isacharunderscore}{\kern0pt}BrakeCaliper{\isacharbrackleft}{\kern0pt}code{\isacharunderscore}{\kern0pt}unfold{\isacharbrackright}{\kern0pt}{\isacharcolon}{\kern0pt}\isanewline}%
\SNIP{definition:OclIsKindOfBrakeCaliper-BrakeCaliper-1}{%
\ \ \ \ \ \ {\isachardoublequoteopen}{\isacharparenleft}{\kern0pt}X{\isacharcolon}{\kern0pt}{\isacharcolon}{\kern0pt}BrakeCaliper{\isacharparenright}{\kern0pt}\ {\isachardot}{\kern0pt}oclIsKindOf{\isacharparenleft}{\kern0pt}BrakeCaliper{\isacharparenright}{\kern0pt}\ {\isasymequiv}\ {\isacharparenleft}{\kern0pt}{\isasymlambda}\ {\isasymtau}\ {\isacharcolon}{\kern0pt}{\isacharcolon}{\kern0pt}\ {\isacharparenleft}{\kern0pt}{\isasymAA}\ st{\isacharparenright}{\kern0pt}{\isachardot}{\kern0pt}\isanewline}%
\SNIP{definition:OclIsKindOfBrakeCaliper-BrakeCaliper-2}{%
\ \ \ \ \ \ \ \ \ \ \ \ case\ X\ {\isasymtau}\ of\isanewline}%
\SNIP{definition:OclIsKindOfBrakeCaliper-BrakeCaliper-3}{%
\ \ \ \ \ \ \ \ \ \ \ \ \ \ {\isasymbottom}\ {\isasymRightarrow}\ invalid\ {\isasymtau}\ {\isacharbar}{\kern0pt}\isanewline}%
\SNIP{definition:OclIsKindOfBrakeCaliper-BrakeCaliper-4}{%
\ \ \ \ \ \ \ \ \ \ \ \ \ \ {\isacharunderscore}{\kern0pt}\ {\isasymRightarrow}\ true\ {\isasymtau}{\isacharparenright}{\kern0pt}{\isachardoublequoteclose}}%
\SNIP{end:8dea1c-0}{%
\setisabellecontext{Brake{\isacharunderscore}{\kern0pt}System}%
\isakeywordTWO{end}\isamarkupfalse%
}%
\SNIP{overloading:OclIsKindOfBrakeHose-0}{%
\setisabellecontext{Brake{\isacharunderscore}{\kern0pt}System}%
\isakeywordONE{overloading}\isamarkupfalse%
\ OclIsKindOf\isactrlsub B\isactrlsub r\isactrlsub a\isactrlsub k\isactrlsub e\isactrlsub H\isactrlsub o\isactrlsub s\isactrlsub e\ {\isasymequiv}\ {\isachardoublequoteopen}OclIsKindOf\isactrlsub B\isactrlsub r\isactrlsub a\isactrlsub k\isactrlsub e\isactrlsub H\isactrlsub o\isactrlsub s\isactrlsub e\ {\isacharcolon}{\kern0pt}{\isacharcolon}{\kern0pt}\isanewline}%
\SNIP{overloading:OclIsKindOfBrakeHose-1}{%
\ \ BrakeHose\ {\isasymRightarrow}\ Boolean{\isachardoublequoteclose}\isanewline}%
\SNIP{overloading:OclIsKindOfBrakeHose-2}{%
\isakeywordTWO{begin}}%
\SNIP{definition:OclIsKindOfBrakeHose-BrakeHose-0}{%
\setisabellecontext{Brake{\isacharunderscore}{\kern0pt}System}%
\isakeywordONE{definition}\isamarkupfalse%
\ OclIsKindOf\isactrlsub B\isactrlsub r\isactrlsub a\isactrlsub k\isactrlsub e\isactrlsub H\isactrlsub o\isactrlsub s\isactrlsub e{\isacharunderscore}{\kern0pt}BrakeHose{\isacharbrackleft}{\kern0pt}code{\isacharunderscore}{\kern0pt}unfold{\isacharbrackright}{\kern0pt}{\isacharcolon}{\kern0pt}\isanewline}%
\SNIP{definition:OclIsKindOfBrakeHose-BrakeHose-1}{%
\ \ \ \ \ \ {\isachardoublequoteopen}{\isacharparenleft}{\kern0pt}X{\isacharcolon}{\kern0pt}{\isacharcolon}{\kern0pt}BrakeHose{\isacharparenright}{\kern0pt}\ {\isachardot}{\kern0pt}oclIsKindOf{\isacharparenleft}{\kern0pt}BrakeHose{\isacharparenright}{\kern0pt}\ {\isasymequiv}\ {\isacharparenleft}{\kern0pt}{\isasymlambda}\ {\isasymtau}\ {\isacharcolon}{\kern0pt}{\isacharcolon}{\kern0pt}\ {\isacharparenleft}{\kern0pt}{\isasymAA}\ st{\isacharparenright}{\kern0pt}{\isachardot}{\kern0pt}\isanewline}%
\SNIP{definition:OclIsKindOfBrakeHose-BrakeHose-2}{%
\ \ \ \ \ \ \ \ \ \ \ \ case\ X\ {\isasymtau}\ of\isanewline}%
\SNIP{definition:OclIsKindOfBrakeHose-BrakeHose-3}{%
\ \ \ \ \ \ \ \ \ \ \ \ \ \ {\isasymbottom}\ {\isasymRightarrow}\ invalid\ {\isasymtau}\ {\isacharbar}{\kern0pt}\isanewline}%
\SNIP{definition:OclIsKindOfBrakeHose-BrakeHose-4}{%
\ \ \ \ \ \ \ \ \ \ \ \ \ \ {\isacharunderscore}{\kern0pt}\ {\isasymRightarrow}\ true\ {\isasymtau}{\isacharparenright}{\kern0pt}{\isachardoublequoteclose}}%
\SNIP{end:8dea1c-0}{%
\setisabellecontext{Brake{\isacharunderscore}{\kern0pt}System}%
\isakeywordTWO{end}\isamarkupfalse%
}%
\SNIP{overloading:OclIsKindOfBrakeDisk-0}{%
\setisabellecontext{Brake{\isacharunderscore}{\kern0pt}System}%
\isakeywordONE{overloading}\isamarkupfalse%
\ OclIsKindOf\isactrlsub B\isactrlsub r\isactrlsub a\isactrlsub k\isactrlsub e\isactrlsub D\isactrlsub i\isactrlsub s\isactrlsub k\ {\isasymequiv}\ {\isachardoublequoteopen}OclIsKindOf\isactrlsub B\isactrlsub r\isactrlsub a\isactrlsub k\isactrlsub e\isactrlsub D\isactrlsub i\isactrlsub s\isactrlsub k\ {\isacharcolon}{\kern0pt}{\isacharcolon}{\kern0pt}\isanewline}%
\SNIP{overloading:OclIsKindOfBrakeDisk-1}{%
\ \ BrakeDisk\ {\isasymRightarrow}\ Boolean{\isachardoublequoteclose}\isanewline}%
\SNIP{overloading:OclIsKindOfBrakeDisk-2}{%
\isakeywordTWO{begin}}%
\SNIP{definition:OclIsKindOfBrakeDisk-BrakeDisk-0}{%
\setisabellecontext{Brake{\isacharunderscore}{\kern0pt}System}%
\isakeywordONE{definition}\isamarkupfalse%
\ OclIsKindOf\isactrlsub B\isactrlsub r\isactrlsub a\isactrlsub k\isactrlsub e\isactrlsub D\isactrlsub i\isactrlsub s\isactrlsub k{\isacharunderscore}{\kern0pt}BrakeDisk{\isacharbrackleft}{\kern0pt}code{\isacharunderscore}{\kern0pt}unfold{\isacharbrackright}{\kern0pt}{\isacharcolon}{\kern0pt}\isanewline}%
\SNIP{definition:OclIsKindOfBrakeDisk-BrakeDisk-1}{%
\ \ \ \ \ \ {\isachardoublequoteopen}{\isacharparenleft}{\kern0pt}X{\isacharcolon}{\kern0pt}{\isacharcolon}{\kern0pt}BrakeDisk{\isacharparenright}{\kern0pt}\ {\isachardot}{\kern0pt}oclIsKindOf{\isacharparenleft}{\kern0pt}BrakeDisk{\isacharparenright}{\kern0pt}\ {\isasymequiv}\ {\isacharparenleft}{\kern0pt}{\isasymlambda}\ {\isasymtau}\ {\isacharcolon}{\kern0pt}{\isacharcolon}{\kern0pt}\ {\isacharparenleft}{\kern0pt}{\isasymAA}\ st{\isacharparenright}{\kern0pt}{\isachardot}{\kern0pt}\isanewline}%
\SNIP{definition:OclIsKindOfBrakeDisk-BrakeDisk-2}{%
\ \ \ \ \ \ \ \ \ \ \ \ case\ X\ {\isasymtau}\ of\isanewline}%
\SNIP{definition:OclIsKindOfBrakeDisk-BrakeDisk-3}{%
\ \ \ \ \ \ \ \ \ \ \ \ \ \ {\isasymbottom}\ {\isasymRightarrow}\ invalid\ {\isasymtau}\ {\isacharbar}{\kern0pt}\isanewline}%
\SNIP{definition:OclIsKindOfBrakeDisk-BrakeDisk-4}{%
\ \ \ \ \ \ \ \ \ \ \ \ \ \ {\isacharunderscore}{\kern0pt}\ {\isasymRightarrow}\ true\ {\isasymtau}{\isacharparenright}{\kern0pt}{\isachardoublequoteclose}}%
\SNIP{end:8dea1c-0}{%
\setisabellecontext{Brake{\isacharunderscore}{\kern0pt}System}%
\isakeywordTWO{end}\isamarkupfalse%
}%
\SNIP{overloading:OclIsKindOfBrakePad-0}{%
\setisabellecontext{Brake{\isacharunderscore}{\kern0pt}System}%
\isakeywordONE{overloading}\isamarkupfalse%
\ OclIsKindOf\isactrlsub B\isactrlsub r\isactrlsub a\isactrlsub k\isactrlsub e\isactrlsub P\isactrlsub a\isactrlsub d\ {\isasymequiv}\ {\isachardoublequoteopen}OclIsKindOf\isactrlsub B\isactrlsub r\isactrlsub a\isactrlsub k\isactrlsub e\isactrlsub P\isactrlsub a\isactrlsub d\ {\isacharcolon}{\kern0pt}{\isacharcolon}{\kern0pt}\isanewline}%
\SNIP{overloading:OclIsKindOfBrakePad-1}{%
\ \ BrakePad\ {\isasymRightarrow}\ Boolean{\isachardoublequoteclose}\isanewline}%
\SNIP{overloading:OclIsKindOfBrakePad-2}{%
\isakeywordTWO{begin}}%
\SNIP{definition:OclIsKindOfBrakePad-BrakePad-0}{%
\setisabellecontext{Brake{\isacharunderscore}{\kern0pt}System}%
\isakeywordONE{definition}\isamarkupfalse%
\ OclIsKindOf\isactrlsub B\isactrlsub r\isactrlsub a\isactrlsub k\isactrlsub e\isactrlsub P\isactrlsub a\isactrlsub d{\isacharunderscore}{\kern0pt}BrakePad{\isacharbrackleft}{\kern0pt}code{\isacharunderscore}{\kern0pt}unfold{\isacharbrackright}{\kern0pt}{\isacharcolon}{\kern0pt}\isanewline}%
\SNIP{definition:OclIsKindOfBrakePad-BrakePad-1}{%
\ \ \ \ \ \ {\isachardoublequoteopen}{\isacharparenleft}{\kern0pt}X{\isacharcolon}{\kern0pt}{\isacharcolon}{\kern0pt}BrakePad{\isacharparenright}{\kern0pt}\ {\isachardot}{\kern0pt}oclIsKindOf{\isacharparenleft}{\kern0pt}BrakePad{\isacharparenright}{\kern0pt}\ {\isasymequiv}\ {\isacharparenleft}{\kern0pt}{\isasymlambda}\ {\isasymtau}\ {\isacharcolon}{\kern0pt}{\isacharcolon}{\kern0pt}\ {\isacharparenleft}{\kern0pt}{\isasymAA}\ st{\isacharparenright}{\kern0pt}{\isachardot}{\kern0pt}\isanewline}%
\SNIP{definition:OclIsKindOfBrakePad-BrakePad-2}{%
\ \ \ \ \ \ \ \ \ \ \ \ case\ X\ {\isasymtau}\ of\isanewline}%
\SNIP{definition:OclIsKindOfBrakePad-BrakePad-3}{%
\ \ \ \ \ \ \ \ \ \ \ \ \ \ {\isasymbottom}\ {\isasymRightarrow}\ invalid\ {\isasymtau}\ {\isacharbar}{\kern0pt}\isanewline}%
\SNIP{definition:OclIsKindOfBrakePad-BrakePad-4}{%
\ \ \ \ \ \ \ \ \ \ \ \ \ \ {\isacharunderscore}{\kern0pt}\ {\isasymRightarrow}\ true\ {\isasymtau}{\isacharparenright}{\kern0pt}{\isachardoublequoteclose}}%
\SNIP{end:8dea1c-0}{%
\setisabellecontext{Brake{\isacharunderscore}{\kern0pt}System}%
\isakeywordTWO{end}\isamarkupfalse%
}%
\SNIP{overloading:OclIsKindOfCAD-Model-0}{%
\setisabellecontext{Brake{\isacharunderscore}{\kern0pt}System}%
\isakeywordONE{overloading}\isamarkupfalse%
\ OclIsKindOf\isactrlsub C\isactrlsub A\isactrlsub D\isactrlsub {\isacharunderscore}{\kern0pt}\isactrlsub M\isactrlsub o\isactrlsub d\isactrlsub e\isactrlsub l\ {\isasymequiv}\ {\isachardoublequoteopen}OclIsKindOf\isactrlsub C\isactrlsub A\isactrlsub D\isactrlsub {\isacharunderscore}{\kern0pt}\isactrlsub M\isactrlsub o\isactrlsub d\isactrlsub e\isactrlsub l\ {\isacharcolon}{\kern0pt}{\isacharcolon}{\kern0pt}\isanewline}%
\SNIP{overloading:OclIsKindOfCAD-Model-1}{%
\ \ CAD{\isacharunderscore}{\kern0pt}Model\ {\isasymRightarrow}\ Boolean{\isachardoublequoteclose}\isanewline}%
\SNIP{overloading:OclIsKindOfCAD-Model-2}{%
\isakeywordTWO{begin}}%
\SNIP{definition:OclIsKindOfCAD-Model-CAD-Model-0}{%
\setisabellecontext{Brake{\isacharunderscore}{\kern0pt}System}%
\isakeywordONE{definition}\isamarkupfalse%
\ OclIsKindOf\isactrlsub C\isactrlsub A\isactrlsub D\isactrlsub {\isacharunderscore}{\kern0pt}\isactrlsub M\isactrlsub o\isactrlsub d\isactrlsub e\isactrlsub l{\isacharunderscore}{\kern0pt}CAD{\isacharunderscore}{\kern0pt}Model{\isacharbrackleft}{\kern0pt}code{\isacharunderscore}{\kern0pt}unfold{\isacharbrackright}{\kern0pt}{\isacharcolon}{\kern0pt}\isanewline}%
\SNIP{definition:OclIsKindOfCAD-Model-CAD-Model-1}{%
\ \ \ \ \ \ {\isachardoublequoteopen}{\isacharparenleft}{\kern0pt}X{\isacharcolon}{\kern0pt}{\isacharcolon}{\kern0pt}CAD{\isacharunderscore}{\kern0pt}Model{\isacharparenright}{\kern0pt}\ {\isachardot}{\kern0pt}oclIsKindOf{\isacharparenleft}{\kern0pt}CAD{\isacharunderscore}{\kern0pt}Model{\isacharparenright}{\kern0pt}\ {\isasymequiv}\ {\isacharparenleft}{\kern0pt}{\isasymlambda}\ {\isasymtau}\ {\isacharcolon}{\kern0pt}{\isacharcolon}{\kern0pt}\ {\isacharparenleft}{\kern0pt}{\isasymAA}\ st{\isacharparenright}{\kern0pt}{\isachardot}{\kern0pt}\isanewline}%
\SNIP{definition:OclIsKindOfCAD-Model-CAD-Model-2}{%
\ \ \ \ \ \ \ \ \ \ \ \ case\ X\ {\isasymtau}\ of\isanewline}%
\SNIP{definition:OclIsKindOfCAD-Model-CAD-Model-3}{%
\ \ \ \ \ \ \ \ \ \ \ \ \ \ {\isasymbottom}\ {\isasymRightarrow}\ invalid\ {\isasymtau}\ {\isacharbar}{\kern0pt}\isanewline}%
\SNIP{definition:OclIsKindOfCAD-Model-CAD-Model-4}{%
\ \ \ \ \ \ \ \ \ \ \ \ \ \ {\isacharunderscore}{\kern0pt}\ {\isasymRightarrow}\ true\ {\isasymtau}{\isacharparenright}{\kern0pt}{\isachardoublequoteclose}}%
\SNIP{end:8dea1c-0}{%
\setisabellecontext{Brake{\isacharunderscore}{\kern0pt}System}%
\isakeywordTWO{end}\isamarkupfalse%
}%
\SNIP{overloading:OclIsKindOfNamespace-0}{%
\setisabellecontext{Brake{\isacharunderscore}{\kern0pt}System}%
\isakeywordONE{overloading}\isamarkupfalse%
\ OclIsKindOf\isactrlsub N\isactrlsub a\isactrlsub m\isactrlsub e\isactrlsub s\isactrlsub p\isactrlsub a\isactrlsub c\isactrlsub e\ {\isasymequiv}\ {\isachardoublequoteopen}OclIsKindOf\isactrlsub N\isactrlsub a\isactrlsub m\isactrlsub e\isactrlsub s\isactrlsub p\isactrlsub a\isactrlsub c\isactrlsub e\ {\isacharcolon}{\kern0pt}{\isacharcolon}{\kern0pt}\isanewline}%
\SNIP{overloading:OclIsKindOfNamespace-1}{%
\ \ Namespace\ {\isasymRightarrow}\ Boolean{\isachardoublequoteclose}\isanewline}%
\SNIP{overloading:OclIsKindOfNamespace-2}{%
\isakeywordTWO{begin}}%
\SNIP{definition:OclIsKindOfNamespace-Namespace-0}{%
\setisabellecontext{Brake{\isacharunderscore}{\kern0pt}System}%
\isakeywordONE{definition}\isamarkupfalse%
\ OclIsKindOf\isactrlsub N\isactrlsub a\isactrlsub m\isactrlsub e\isactrlsub s\isactrlsub p\isactrlsub a\isactrlsub c\isactrlsub e{\isacharunderscore}{\kern0pt}Namespace{\isacharbrackleft}{\kern0pt}code{\isacharunderscore}{\kern0pt}unfold{\isacharbrackright}{\kern0pt}{\isacharcolon}{\kern0pt}\isanewline}%
\SNIP{definition:OclIsKindOfNamespace-Namespace-1}{%
\ \ \ \ \ \ {\isachardoublequoteopen}{\isacharparenleft}{\kern0pt}X{\isacharcolon}{\kern0pt}{\isacharcolon}{\kern0pt}Namespace{\isacharparenright}{\kern0pt}\ {\isachardot}{\kern0pt}oclIsKindOf{\isacharparenleft}{\kern0pt}Namespace{\isacharparenright}{\kern0pt}\ {\isasymequiv}\ {\isacharparenleft}{\kern0pt}{\isasymlambda}\ {\isasymtau}\ {\isacharcolon}{\kern0pt}{\isacharcolon}{\kern0pt}\ {\isacharparenleft}{\kern0pt}{\isasymAA}\ st{\isacharparenright}{\kern0pt}{\isachardot}{\kern0pt}\isanewline}%
\SNIP{definition:OclIsKindOfNamespace-Namespace-2}{%
\ \ \ \ \ \ \ \ \ \ \ \ case\ X\ {\isasymtau}\ of\isanewline}%
\SNIP{definition:OclIsKindOfNamespace-Namespace-3}{%
\ \ \ \ \ \ \ \ \ \ \ \ \ \ {\isasymbottom}\ {\isasymRightarrow}\ invalid\ {\isasymtau}\ {\isacharbar}{\kern0pt}\isanewline}%
\SNIP{definition:OclIsKindOfNamespace-Namespace-4}{%
\ \ \ \ \ \ \ \ \ \ \ \ \ \ {\isacharunderscore}{\kern0pt}\ {\isasymRightarrow}\ true\ {\isasymtau}{\isacharparenright}{\kern0pt}{\isachardoublequoteclose}}%
\SNIP{end:8dea1c-0}{%
\setisabellecontext{Brake{\isacharunderscore}{\kern0pt}System}%
\isakeywordTWO{end}\isamarkupfalse%
}%
\SNIP{overloading:OclIsKindOfParameter-0}{%
\setisabellecontext{Brake{\isacharunderscore}{\kern0pt}System}%
\isakeywordONE{overloading}\isamarkupfalse%
\ OclIsKindOf\isactrlsub P\isactrlsub a\isactrlsub r\isactrlsub a\isactrlsub m\isactrlsub e\isactrlsub t\isactrlsub e\isactrlsub r\ {\isasymequiv}\ {\isachardoublequoteopen}OclIsKindOf\isactrlsub P\isactrlsub a\isactrlsub r\isactrlsub a\isactrlsub m\isactrlsub e\isactrlsub t\isactrlsub e\isactrlsub r\ {\isacharcolon}{\kern0pt}{\isacharcolon}{\kern0pt}\isanewline}%
\SNIP{overloading:OclIsKindOfParameter-1}{%
\ \ Parameter\ {\isasymRightarrow}\ Boolean{\isachardoublequoteclose}\isanewline}%
\SNIP{overloading:OclIsKindOfParameter-2}{%
\isakeywordTWO{begin}}%
\SNIP{definition:OclIsKindOfParameter-Parameter-0}{%
\setisabellecontext{Brake{\isacharunderscore}{\kern0pt}System}%
\isakeywordONE{definition}\isamarkupfalse%
\ OclIsKindOf\isactrlsub P\isactrlsub a\isactrlsub r\isactrlsub a\isactrlsub m\isactrlsub e\isactrlsub t\isactrlsub e\isactrlsub r{\isacharunderscore}{\kern0pt}Parameter{\isacharbrackleft}{\kern0pt}code{\isacharunderscore}{\kern0pt}unfold{\isacharbrackright}{\kern0pt}{\isacharcolon}{\kern0pt}\isanewline}%
\SNIP{definition:OclIsKindOfParameter-Parameter-1}{%
\ \ \ \ \ \ {\isachardoublequoteopen}{\isacharparenleft}{\kern0pt}X{\isacharcolon}{\kern0pt}{\isacharcolon}{\kern0pt}Parameter{\isacharparenright}{\kern0pt}\ {\isachardot}{\kern0pt}oclIsKindOf{\isacharparenleft}{\kern0pt}Parameter{\isacharparenright}{\kern0pt}\ {\isasymequiv}\ {\isacharparenleft}{\kern0pt}{\isasymlambda}\ {\isasymtau}\ {\isacharcolon}{\kern0pt}{\isacharcolon}{\kern0pt}\ {\isacharparenleft}{\kern0pt}{\isasymAA}\ st{\isacharparenright}{\kern0pt}{\isachardot}{\kern0pt}\isanewline}%
\SNIP{definition:OclIsKindOfParameter-Parameter-2}{%
\ \ \ \ \ \ \ \ \ \ \ \ case\ X\ {\isasymtau}\ of\isanewline}%
\SNIP{definition:OclIsKindOfParameter-Parameter-3}{%
\ \ \ \ \ \ \ \ \ \ \ \ \ \ {\isasymbottom}\ {\isasymRightarrow}\ invalid\ {\isasymtau}\ {\isacharbar}{\kern0pt}\isanewline}%
\SNIP{definition:OclIsKindOfParameter-Parameter-4}{%
\ \ \ \ \ \ \ \ \ \ \ \ \ \ {\isacharunderscore}{\kern0pt}\ {\isasymRightarrow}\ true\ {\isasymtau}{\isacharparenright}{\kern0pt}{\isachardoublequoteclose}}%
\SNIP{end:8dea1c-0}{%
\setisabellecontext{Brake{\isacharunderscore}{\kern0pt}System}%
\isakeywordTWO{end}\isamarkupfalse%
}%
\SNIP{overloading:OclIsKindOfParameter-0}{%
\setisabellecontext{Brake{\isacharunderscore}{\kern0pt}System}%
\isakeywordONE{overloading}\isamarkupfalse%
\ OclIsKindOf\isactrlsub P\isactrlsub a\isactrlsub r\isactrlsub a\isactrlsub m\isactrlsub e\isactrlsub t\isactrlsub e\isactrlsub r\ {\isasymequiv}\ {\isachardoublequoteopen}OclIsKindOf\isactrlsub P\isactrlsub a\isactrlsub r\isactrlsub a\isactrlsub m\isactrlsub e\isactrlsub t\isactrlsub e\isactrlsub r\ {\isacharcolon}{\kern0pt}{\isacharcolon}{\kern0pt}\isanewline}%
\SNIP{overloading:OclIsKindOfParameter-1}{%
\ \ NumericParameter\ {\isasymRightarrow}\ Boolean{\isachardoublequoteclose}\isanewline}%
\SNIP{overloading:OclIsKindOfParameter-2}{%
\isakeywordTWO{begin}}%
\SNIP{definition:OclIsKindOfParameter-NumericParameter-0}{%
\setisabellecontext{Brake{\isacharunderscore}{\kern0pt}System}%
\isakeywordONE{definition}\isamarkupfalse%
\ OclIsKindOf\isactrlsub P\isactrlsub a\isactrlsub r\isactrlsub a\isactrlsub m\isactrlsub e\isactrlsub t\isactrlsub e\isactrlsub r{\isacharunderscore}{\kern0pt}NumericParameter{\isacharbrackleft}{\kern0pt}code{\isacharunderscore}{\kern0pt}unfold{\isacharbrackright}{\kern0pt}{\isacharcolon}{\kern0pt}\isanewline}%
\SNIP{definition:OclIsKindOfParameter-NumericParameter-1}{%
\ \ \ \ \ \ {\isachardoublequoteopen}{\isacharparenleft}{\kern0pt}X{\isacharcolon}{\kern0pt}{\isacharcolon}{\kern0pt}NumericParameter{\isacharparenright}{\kern0pt}\ {\isachardot}{\kern0pt}oclIsKindOf{\isacharparenleft}{\kern0pt}Parameter{\isacharparenright}{\kern0pt}\ {\isasymequiv}\ {\isacharparenleft}{\kern0pt}{\isasymlambda}\ {\isasymtau}\ {\isacharcolon}{\kern0pt}{\isacharcolon}{\kern0pt}\ {\isacharparenleft}{\kern0pt}{\isasymAA}\ st{\isacharparenright}{\kern0pt}{\isachardot}{\kern0pt}\isanewline}%
\SNIP{definition:OclIsKindOfParameter-NumericParameter-2}{%
\ \ \ \ \ \ \ \ \ \ \ \ case\ X\ {\isasymtau}\ of\isanewline}%
\SNIP{definition:OclIsKindOfParameter-NumericParameter-3}{%
\ \ \ \ \ \ \ \ \ \ \ \ \ \ {\isasymbottom}\ {\isasymRightarrow}\ invalid\ {\isasymtau}\ {\isacharbar}{\kern0pt}\isanewline}%
\SNIP{definition:OclIsKindOfParameter-NumericParameter-4}{%
\ \ \ \ \ \ \ \ \ \ \ \ \ \ {\isacharunderscore}{\kern0pt}\ {\isasymRightarrow}\ true\ {\isasymtau}{\isacharparenright}{\kern0pt}{\isachardoublequoteclose}}%
\SNIP{end:8dea1c-0}{%
\setisabellecontext{Brake{\isacharunderscore}{\kern0pt}System}%
\isakeywordTWO{end}\isamarkupfalse%
}%
\SNIP{overloading:OclIsKindOfParameter-0}{%
\setisabellecontext{Brake{\isacharunderscore}{\kern0pt}System}%
\isakeywordONE{overloading}\isamarkupfalse%
\ OclIsKindOf\isactrlsub P\isactrlsub a\isactrlsub r\isactrlsub a\isactrlsub m\isactrlsub e\isactrlsub t\isactrlsub e\isactrlsub r\ {\isasymequiv}\ {\isachardoublequoteopen}OclIsKindOf\isactrlsub P\isactrlsub a\isactrlsub r\isactrlsub a\isactrlsub m\isactrlsub e\isactrlsub t\isactrlsub e\isactrlsub r\ {\isacharcolon}{\kern0pt}{\isacharcolon}{\kern0pt}\isanewline}%
\SNIP{overloading:OclIsKindOfParameter-1}{%
\ \ StringParameter\ {\isasymRightarrow}\ Boolean{\isachardoublequoteclose}\isanewline}%
\SNIP{overloading:OclIsKindOfParameter-2}{%
\isakeywordTWO{begin}}%
\SNIP{definition:OclIsKindOfParameter-StringParameter-0}{%
\setisabellecontext{Brake{\isacharunderscore}{\kern0pt}System}%
\isakeywordONE{definition}\isamarkupfalse%
\ OclIsKindOf\isactrlsub P\isactrlsub a\isactrlsub r\isactrlsub a\isactrlsub m\isactrlsub e\isactrlsub t\isactrlsub e\isactrlsub r{\isacharunderscore}{\kern0pt}StringParameter{\isacharbrackleft}{\kern0pt}code{\isacharunderscore}{\kern0pt}unfold{\isacharbrackright}{\kern0pt}{\isacharcolon}{\kern0pt}\isanewline}%
\SNIP{definition:OclIsKindOfParameter-StringParameter-1}{%
\ \ \ \ \ \ {\isachardoublequoteopen}{\isacharparenleft}{\kern0pt}X{\isacharcolon}{\kern0pt}{\isacharcolon}{\kern0pt}StringParameter{\isacharparenright}{\kern0pt}\ {\isachardot}{\kern0pt}oclIsKindOf{\isacharparenleft}{\kern0pt}Parameter{\isacharparenright}{\kern0pt}\ {\isasymequiv}\ {\isacharparenleft}{\kern0pt}{\isasymlambda}\ {\isasymtau}\ {\isacharcolon}{\kern0pt}{\isacharcolon}{\kern0pt}\ {\isacharparenleft}{\kern0pt}{\isasymAA}\ st{\isacharparenright}{\kern0pt}{\isachardot}{\kern0pt}\isanewline}%
\SNIP{definition:OclIsKindOfParameter-StringParameter-2}{%
\ \ \ \ \ \ \ \ \ \ \ \ case\ X\ {\isasymtau}\ of\isanewline}%
\SNIP{definition:OclIsKindOfParameter-StringParameter-3}{%
\ \ \ \ \ \ \ \ \ \ \ \ \ \ {\isasymbottom}\ {\isasymRightarrow}\ invalid\ {\isasymtau}\ {\isacharbar}{\kern0pt}\isanewline}%
\SNIP{definition:OclIsKindOfParameter-StringParameter-4}{%
\ \ \ \ \ \ \ \ \ \ \ \ \ \ {\isacharunderscore}{\kern0pt}\ {\isasymRightarrow}\ true\ {\isasymtau}{\isacharparenright}{\kern0pt}{\isachardoublequoteclose}}%
\SNIP{end:8dea1c-0}{%
\setisabellecontext{Brake{\isacharunderscore}{\kern0pt}System}%
\isakeywordTWO{end}\isamarkupfalse%
}%
\SNIP{overloading:OclIsKindOfParameter-0}{%
\setisabellecontext{Brake{\isacharunderscore}{\kern0pt}System}%
\isakeywordONE{overloading}\isamarkupfalse%
\ OclIsKindOf\isactrlsub P\isactrlsub a\isactrlsub r\isactrlsub a\isactrlsub m\isactrlsub e\isactrlsub t\isactrlsub e\isactrlsub r\ {\isasymequiv}\ {\isachardoublequoteopen}OclIsKindOf\isactrlsub P\isactrlsub a\isactrlsub r\isactrlsub a\isactrlsub m\isactrlsub e\isactrlsub t\isactrlsub e\isactrlsub r\ {\isacharcolon}{\kern0pt}{\isacharcolon}{\kern0pt}\isanewline}%
\SNIP{overloading:OclIsKindOfParameter-1}{%
\ \ BooleanParameter\ {\isasymRightarrow}\ Boolean{\isachardoublequoteclose}\isanewline}%
\SNIP{overloading:OclIsKindOfParameter-2}{%
\isakeywordTWO{begin}}%
\SNIP{definition:OclIsKindOfParameter-BooleanParameter-0}{%
\setisabellecontext{Brake{\isacharunderscore}{\kern0pt}System}%
\isakeywordONE{definition}\isamarkupfalse%
\ OclIsKindOf\isactrlsub P\isactrlsub a\isactrlsub r\isactrlsub a\isactrlsub m\isactrlsub e\isactrlsub t\isactrlsub e\isactrlsub r{\isacharunderscore}{\kern0pt}BooleanParameter{\isacharbrackleft}{\kern0pt}code{\isacharunderscore}{\kern0pt}unfold{\isacharbrackright}{\kern0pt}{\isacharcolon}{\kern0pt}\isanewline}%
\SNIP{definition:OclIsKindOfParameter-BooleanParameter-1}{%
\ \ \ \ \ \ {\isachardoublequoteopen}{\isacharparenleft}{\kern0pt}X{\isacharcolon}{\kern0pt}{\isacharcolon}{\kern0pt}BooleanParameter{\isacharparenright}{\kern0pt}\ {\isachardot}{\kern0pt}oclIsKindOf{\isacharparenleft}{\kern0pt}Parameter{\isacharparenright}{\kern0pt}\ {\isasymequiv}\ {\isacharparenleft}{\kern0pt}{\isasymlambda}\ {\isasymtau}\ {\isacharcolon}{\kern0pt}{\isacharcolon}{\kern0pt}\ {\isacharparenleft}{\kern0pt}{\isasymAA}\ st{\isacharparenright}{\kern0pt}{\isachardot}{\kern0pt}\isanewline}%
\SNIP{definition:OclIsKindOfParameter-BooleanParameter-2}{%
\ \ \ \ \ \ \ \ \ \ \ \ case\ X\ {\isasymtau}\ of\isanewline}%
\SNIP{definition:OclIsKindOfParameter-BooleanParameter-3}{%
\ \ \ \ \ \ \ \ \ \ \ \ \ \ {\isasymbottom}\ {\isasymRightarrow}\ invalid\ {\isasymtau}\ {\isacharbar}{\kern0pt}\isanewline}%
\SNIP{definition:OclIsKindOfParameter-BooleanParameter-4}{%
\ \ \ \ \ \ \ \ \ \ \ \ \ \ {\isacharunderscore}{\kern0pt}\ {\isasymRightarrow}\ true\ {\isasymtau}{\isacharparenright}{\kern0pt}{\isachardoublequoteclose}}%
\SNIP{end:8dea1c-0}{%
\setisabellecontext{Brake{\isacharunderscore}{\kern0pt}System}%
\isakeywordTWO{end}\isamarkupfalse%
}%
\SNIP{overloading:OclIsKindOfNumericParameter-0}{%
\setisabellecontext{Brake{\isacharunderscore}{\kern0pt}System}%
\isakeywordONE{overloading}\isamarkupfalse%
\ OclIsKindOf\isactrlsub N\isactrlsub u\isactrlsub m\isactrlsub e\isactrlsub r\isactrlsub i\isactrlsub c\isactrlsub P\isactrlsub a\isactrlsub r\isactrlsub a\isactrlsub m\isactrlsub e\isactrlsub t\isactrlsub e\isactrlsub r\ {\isasymequiv}\ {\isachardoublequoteopen}OclIsKindOf\isactrlsub N\isactrlsub u\isactrlsub m\isactrlsub e\isactrlsub r\isactrlsub i\isactrlsub c\isactrlsub P\isactrlsub a\isactrlsub r\isactrlsub a\isactrlsub m\isactrlsub e\isactrlsub t\isactrlsub e\isactrlsub r\ {\isacharcolon}{\kern0pt}{\isacharcolon}{\kern0pt}\isanewline}%
\SNIP{overloading:OclIsKindOfNumericParameter-1}{%
\ \ NumericParameter\ {\isasymRightarrow}\ Boolean{\isachardoublequoteclose}\isanewline}%
\SNIP{overloading:OclIsKindOfNumericParameter-2}{%
\isakeywordTWO{begin}}%
\SNIP{definition:OclIsKindOfNumericParameter-NumericParameter-0}{%
\setisabellecontext{Brake{\isacharunderscore}{\kern0pt}System}%
\isakeywordONE{definition}\isamarkupfalse%
\ OclIsKindOf\isactrlsub N\isactrlsub u\isactrlsub m\isactrlsub e\isactrlsub r\isactrlsub i\isactrlsub c\isactrlsub P\isactrlsub a\isactrlsub r\isactrlsub a\isactrlsub m\isactrlsub e\isactrlsub t\isactrlsub e\isactrlsub r{\isacharunderscore}{\kern0pt}NumericParameter{\isacharbrackleft}{\kern0pt}code{\isacharunderscore}{\kern0pt}unfold{\isacharbrackright}{\kern0pt}{\isacharcolon}{\kern0pt}\isanewline}%
\SNIP{definition:OclIsKindOfNumericParameter-NumericParameter-1}{%
\ \ \ \ \ \ {\isachardoublequoteopen}{\isacharparenleft}{\kern0pt}X{\isacharcolon}{\kern0pt}{\isacharcolon}{\kern0pt}NumericParameter{\isacharparenright}{\kern0pt}\ {\isachardot}{\kern0pt}oclIsKindOf{\isacharparenleft}{\kern0pt}NumericParameter{\isacharparenright}{\kern0pt}\ {\isasymequiv}\ {\isacharparenleft}{\kern0pt}{\isasymlambda}\ {\isasymtau}\ {\isacharcolon}{\kern0pt}{\isacharcolon}{\kern0pt}\ {\isacharparenleft}{\kern0pt}{\isasymAA}\ st{\isacharparenright}{\kern0pt}{\isachardot}{\kern0pt}\isanewline}%
\SNIP{definition:OclIsKindOfNumericParameter-NumericParameter-2}{%
\ \ \ \ \ \ \ \ \ \ \ \ case\ X\ {\isasymtau}\ of\isanewline}%
\SNIP{definition:OclIsKindOfNumericParameter-NumericParameter-3}{%
\ \ \ \ \ \ \ \ \ \ \ \ \ \ {\isasymbottom}\ {\isasymRightarrow}\ invalid\ {\isasymtau}\ {\isacharbar}{\kern0pt}\isanewline}%
\SNIP{definition:OclIsKindOfNumericParameter-NumericParameter-4}{%
\ \ \ \ \ \ \ \ \ \ \ \ \ \ {\isacharunderscore}{\kern0pt}\ {\isasymRightarrow}\ true\ {\isasymtau}{\isacharparenright}{\kern0pt}{\isachardoublequoteclose}}%
\SNIP{end:8dea1c-0}{%
\setisabellecontext{Brake{\isacharunderscore}{\kern0pt}System}%
\isakeywordTWO{end}\isamarkupfalse%
}%
\SNIP{overloading:OclIsKindOfStringParameter-0}{%
\setisabellecontext{Brake{\isacharunderscore}{\kern0pt}System}%
\isakeywordONE{overloading}\isamarkupfalse%
\ OclIsKindOf\isactrlsub S\isactrlsub t\isactrlsub r\isactrlsub i\isactrlsub n\isactrlsub g\isactrlsub P\isactrlsub a\isactrlsub r\isactrlsub a\isactrlsub m\isactrlsub e\isactrlsub t\isactrlsub e\isactrlsub r\ {\isasymequiv}\ {\isachardoublequoteopen}OclIsKindOf\isactrlsub S\isactrlsub t\isactrlsub r\isactrlsub i\isactrlsub n\isactrlsub g\isactrlsub P\isactrlsub a\isactrlsub r\isactrlsub a\isactrlsub m\isactrlsub e\isactrlsub t\isactrlsub e\isactrlsub r\ {\isacharcolon}{\kern0pt}{\isacharcolon}{\kern0pt}\isanewline}%
\SNIP{overloading:OclIsKindOfStringParameter-1}{%
\ \ StringParameter\ {\isasymRightarrow}\ Boolean{\isachardoublequoteclose}\isanewline}%
\SNIP{overloading:OclIsKindOfStringParameter-2}{%
\isakeywordTWO{begin}}%
\SNIP{definition:OclIsKindOfStringParameter-StringParameter-0}{%
\setisabellecontext{Brake{\isacharunderscore}{\kern0pt}System}%
\isakeywordONE{definition}\isamarkupfalse%
\ OclIsKindOf\isactrlsub S\isactrlsub t\isactrlsub r\isactrlsub i\isactrlsub n\isactrlsub g\isactrlsub P\isactrlsub a\isactrlsub r\isactrlsub a\isactrlsub m\isactrlsub e\isactrlsub t\isactrlsub e\isactrlsub r{\isacharunderscore}{\kern0pt}StringParameter{\isacharbrackleft}{\kern0pt}code{\isacharunderscore}{\kern0pt}unfold{\isacharbrackright}{\kern0pt}{\isacharcolon}{\kern0pt}\isanewline}%
\SNIP{definition:OclIsKindOfStringParameter-StringParameter-1}{%
\ \ \ \ \ \ {\isachardoublequoteopen}{\isacharparenleft}{\kern0pt}X{\isacharcolon}{\kern0pt}{\isacharcolon}{\kern0pt}StringParameter{\isacharparenright}{\kern0pt}\ {\isachardot}{\kern0pt}oclIsKindOf{\isacharparenleft}{\kern0pt}StringParameter{\isacharparenright}{\kern0pt}\ {\isasymequiv}\ {\isacharparenleft}{\kern0pt}{\isasymlambda}\ {\isasymtau}\ {\isacharcolon}{\kern0pt}{\isacharcolon}{\kern0pt}\ {\isacharparenleft}{\kern0pt}{\isasymAA}\ st{\isacharparenright}{\kern0pt}{\isachardot}{\kern0pt}\isanewline}%
\SNIP{definition:OclIsKindOfStringParameter-StringParameter-2}{%
\ \ \ \ \ \ \ \ \ \ \ \ case\ X\ {\isasymtau}\ of\isanewline}%
\SNIP{definition:OclIsKindOfStringParameter-StringParameter-3}{%
\ \ \ \ \ \ \ \ \ \ \ \ \ \ {\isasymbottom}\ {\isasymRightarrow}\ invalid\ {\isasymtau}\ {\isacharbar}{\kern0pt}\isanewline}%
\SNIP{definition:OclIsKindOfStringParameter-StringParameter-4}{%
\ \ \ \ \ \ \ \ \ \ \ \ \ \ {\isacharunderscore}{\kern0pt}\ {\isasymRightarrow}\ true\ {\isasymtau}{\isacharparenright}{\kern0pt}{\isachardoublequoteclose}}%
\SNIP{end:8dea1c-0}{%
\setisabellecontext{Brake{\isacharunderscore}{\kern0pt}System}%
\isakeywordTWO{end}\isamarkupfalse%
}%
\SNIP{overloading:OclIsKindOfBooleanParameter-0}{%
\setisabellecontext{Brake{\isacharunderscore}{\kern0pt}System}%
\isakeywordONE{overloading}\isamarkupfalse%
\ OclIsKindOf\isactrlsub B\isactrlsub o\isactrlsub o\isactrlsub l\isactrlsub e\isactrlsub a\isactrlsub n\isactrlsub P\isactrlsub a\isactrlsub r\isactrlsub a\isactrlsub m\isactrlsub e\isactrlsub t\isactrlsub e\isactrlsub r\ {\isasymequiv}\ {\isachardoublequoteopen}OclIsKindOf\isactrlsub B\isactrlsub o\isactrlsub o\isactrlsub l\isactrlsub e\isactrlsub a\isactrlsub n\isactrlsub P\isactrlsub a\isactrlsub r\isactrlsub a\isactrlsub m\isactrlsub e\isactrlsub t\isactrlsub e\isactrlsub r\ {\isacharcolon}{\kern0pt}{\isacharcolon}{\kern0pt}\isanewline}%
\SNIP{overloading:OclIsKindOfBooleanParameter-1}{%
\ \ BooleanParameter\ {\isasymRightarrow}\ Boolean{\isachardoublequoteclose}\isanewline}%
\SNIP{overloading:OclIsKindOfBooleanParameter-2}{%
\isakeywordTWO{begin}}%
\SNIP{definition:OclIsKindOfBooleanParameter-BooleanParameter-0}{%
\setisabellecontext{Brake{\isacharunderscore}{\kern0pt}System}%
\isakeywordONE{definition}\isamarkupfalse%
\ OclIsKindOf\isactrlsub B\isactrlsub o\isactrlsub o\isactrlsub l\isactrlsub e\isactrlsub a\isactrlsub n\isactrlsub P\isactrlsub a\isactrlsub r\isactrlsub a\isactrlsub m\isactrlsub e\isactrlsub t\isactrlsub e\isactrlsub r{\isacharunderscore}{\kern0pt}BooleanParameter{\isacharbrackleft}{\kern0pt}code{\isacharunderscore}{\kern0pt}unfold{\isacharbrackright}{\kern0pt}{\isacharcolon}{\kern0pt}\isanewline}%
\SNIP{definition:OclIsKindOfBooleanParameter-BooleanParameter-1}{%
\ \ \ \ \ \ {\isachardoublequoteopen}{\isacharparenleft}{\kern0pt}X{\isacharcolon}{\kern0pt}{\isacharcolon}{\kern0pt}BooleanParameter{\isacharparenright}{\kern0pt}\ {\isachardot}{\kern0pt}oclIsKindOf{\isacharparenleft}{\kern0pt}BooleanParameter{\isacharparenright}{\kern0pt}\ {\isasymequiv}\ {\isacharparenleft}{\kern0pt}{\isasymlambda}\ {\isasymtau}\ {\isacharcolon}{\kern0pt}{\isacharcolon}{\kern0pt}\ {\isacharparenleft}{\kern0pt}{\isasymAA}\ st{\isacharparenright}{\kern0pt}{\isachardot}{\kern0pt}\isanewline}%
\SNIP{definition:OclIsKindOfBooleanParameter-BooleanParameter-2}{%
\ \ \ \ \ \ \ \ \ \ \ \ case\ X\ {\isasymtau}\ of\isanewline}%
\SNIP{definition:OclIsKindOfBooleanParameter-BooleanParameter-3}{%
\ \ \ \ \ \ \ \ \ \ \ \ \ \ {\isasymbottom}\ {\isasymRightarrow}\ invalid\ {\isasymtau}\ {\isacharbar}{\kern0pt}\isanewline}%
\SNIP{definition:OclIsKindOfBooleanParameter-BooleanParameter-4}{%
\ \ \ \ \ \ \ \ \ \ \ \ \ \ {\isacharunderscore}{\kern0pt}\ {\isasymRightarrow}\ true\ {\isasymtau}{\isacharparenright}{\kern0pt}{\isachardoublequoteclose}}%
\SNIP{end:8dea1c-0}{%
\setisabellecontext{Brake{\isacharunderscore}{\kern0pt}System}%
\isakeywordTWO{end}\isamarkupfalse%
}%
\SNIP{lemma:cp-OclIsKindOfBrakeSystem-BrakeSystem-BrakeSystem-0}{%
\setisabellecontext{Brake{\isacharunderscore}{\kern0pt}System}%
\isakeywordONE{lemma}\isamarkupfalse%
\ cp{\isacharunderscore}{\kern0pt}OclIsKindOf\isactrlsub B\isactrlsub r\isactrlsub a\isactrlsub k\isactrlsub e\isactrlsub S\isactrlsub y\isactrlsub s\isactrlsub t\isactrlsub e\isactrlsub m{\isacharunderscore}{\kern0pt}BrakeSystem{\isacharunderscore}{\kern0pt}BrakeSystem{\isacharcolon}{\kern0pt}\isanewline}%
\SNIP{lemma:cp-OclIsKindOfBrakeSystem-BrakeSystem-BrakeSystem-1}{%
\ \ \isakeywordTWO{fixes}\ P\ {\isacharcolon}{\kern0pt}{\isacharcolon}{\kern0pt}\ {\isachardoublequoteopen}BrakeSystem\ {\isasymRightarrow}\ BrakeSystem{\isachardoublequoteclose}\isanewline}%
\SNIP{lemma:cp-OclIsKindOfBrakeSystem-BrakeSystem-BrakeSystem-2}{%
\ \ \isakeywordTWO{shows}\ {\isachardoublequoteopen}cp\ P\ {\isasymLongrightarrow}\ cp{\isacharparenleft}{\kern0pt}{\isasymlambda}\ X{\isacharcolon}{\kern0pt}{\isacharcolon}{\kern0pt}BrakeSystem{\isachardot}{\kern0pt}\ {\isacharparenleft}{\kern0pt}{\isacharparenleft}{\kern0pt}P\ X{\isacharparenright}{\kern0pt}\ {\isachardot}{\kern0pt}oclIsKindOf{\isacharparenleft}{\kern0pt}BrakeSystem{\isacharparenright}{\kern0pt}{\isacharparenright}{\kern0pt}{\isacharparenright}{\kern0pt}{\isachardoublequoteclose}\isadelimproof
\endisadelimproof
\isanewline}%
\SNIP{lemma:cp-OclIsKindOfBrakeSystem-BrakeSystem-BrakeSystem-3}{%
\isadelimproof
\ \ \endisadelimproof
\isatagproof
\isakeywordONE{unfolding}\isamarkupfalse%
\ OclIsKindOf\isactrlsub B\isactrlsub r\isactrlsub a\isactrlsub k\isactrlsub e\isactrlsub S\isactrlsub y\isactrlsub s\isactrlsub t\isactrlsub e\isactrlsub m{\isacharunderscore}{\kern0pt}BrakeSystem%
\endisatagproof
\isanewline}%
\SNIP{lemma:cp-OclIsKindOfBrakeSystem-BrakeSystem-BrakeSystem-4}{%
\isatagproof
\ \ \isakeywordONE{by}\isamarkupfalse%
\ {\isacharparenleft}{\kern0pt}rule\ cpI{\isadigit{1}}{\isacharcomma}{\kern0pt}\ safe{\isacharparenright}{\kern0pt}\endisatagproof
\isadelimproof
\endisadelimproof
}%
\SNIP{lemma:cp-OclIsKindOfBrakeComponent-BrakeComponent-BrakeComponent-0}{%
\setisabellecontext{Brake{\isacharunderscore}{\kern0pt}System}%
\isakeywordONE{lemma}\isamarkupfalse%
\ cp{\isacharunderscore}{\kern0pt}OclIsKindOf\isactrlsub B\isactrlsub r\isactrlsub a\isactrlsub k\isactrlsub e\isactrlsub C\isactrlsub o\isactrlsub m\isactrlsub p\isactrlsub o\isactrlsub n\isactrlsub e\isactrlsub n\isactrlsub t{\isacharunderscore}{\kern0pt}BrakeComponent{\isacharunderscore}{\kern0pt}BrakeComponent{\isacharcolon}{\kern0pt}\isanewline}%
\SNIP{lemma:cp-OclIsKindOfBrakeComponent-BrakeComponent-BrakeComponent-1}{%
\ \ \isakeywordTWO{fixes}\ P\ {\isacharcolon}{\kern0pt}{\isacharcolon}{\kern0pt}\ {\isachardoublequoteopen}BrakeComponent\ {\isasymRightarrow}\ BrakeComponent{\isachardoublequoteclose}\isanewline}%
\SNIP{lemma:cp-OclIsKindOfBrakeComponent-BrakeComponent-BrakeComponent-2}{%
\ \ \isakeywordTWO{shows}\ {\isachardoublequoteopen}cp\ P\ {\isasymLongrightarrow}\ cp{\isacharparenleft}{\kern0pt}{\isasymlambda}\ X{\isacharcolon}{\kern0pt}{\isacharcolon}{\kern0pt}BrakeComponent{\isachardot}{\kern0pt}\ {\isacharparenleft}{\kern0pt}{\isacharparenleft}{\kern0pt}P\ X{\isacharparenright}{\kern0pt}\ {\isachardot}{\kern0pt}oclIsKindOf{\isacharparenleft}{\kern0pt}BrakeComponent{\isacharparenright}{\kern0pt}{\isacharparenright}{\kern0pt}{\isacharparenright}{\kern0pt}{\isachardoublequoteclose}\isadelimproof
\endisadelimproof
\isanewline}%
\SNIP{lemma:cp-OclIsKindOfBrakeComponent-BrakeComponent-BrakeComponent-3}{%
\isadelimproof
\ \ \endisadelimproof
\isatagproof
\isakeywordONE{unfolding}\isamarkupfalse%
\ OclIsKindOf\isactrlsub B\isactrlsub r\isactrlsub a\isactrlsub k\isactrlsub e\isactrlsub C\isactrlsub o\isactrlsub m\isactrlsub p\isactrlsub o\isactrlsub n\isactrlsub e\isactrlsub n\isactrlsub t{\isacharunderscore}{\kern0pt}BrakeComponent%
\endisatagproof
\isanewline}%
\SNIP{lemma:cp-OclIsKindOfBrakeComponent-BrakeComponent-BrakeComponent-4}{%
\isatagproof
\ \ \isakeywordONE{by}\isamarkupfalse%
\ {\isacharparenleft}{\kern0pt}rule\ cpI{\isadigit{1}}{\isacharcomma}{\kern0pt}\ safe{\isacharparenright}{\kern0pt}\endisatagproof
\isadelimproof
\endisadelimproof
}%
\SNIP{lemma:cp-OclIsKindOfABSSensor-ABSSensor-ABSSensor-0}{%
\setisabellecontext{Brake{\isacharunderscore}{\kern0pt}System}%
\isakeywordONE{lemma}\isamarkupfalse%
\ cp{\isacharunderscore}{\kern0pt}OclIsKindOf\isactrlsub A\isactrlsub B\isactrlsub S\isactrlsub S\isactrlsub e\isactrlsub n\isactrlsub s\isactrlsub o\isactrlsub r{\isacharunderscore}{\kern0pt}ABSSensor{\isacharunderscore}{\kern0pt}ABSSensor{\isacharcolon}{\kern0pt}\isanewline}%
\SNIP{lemma:cp-OclIsKindOfABSSensor-ABSSensor-ABSSensor-1}{%
\ \ \isakeywordTWO{fixes}\ P\ {\isacharcolon}{\kern0pt}{\isacharcolon}{\kern0pt}\ {\isachardoublequoteopen}ABSSensor\ {\isasymRightarrow}\ ABSSensor{\isachardoublequoteclose}\isanewline}%
\SNIP{lemma:cp-OclIsKindOfABSSensor-ABSSensor-ABSSensor-2}{%
\ \ \isakeywordTWO{shows}\ {\isachardoublequoteopen}cp\ P\ {\isasymLongrightarrow}\ cp{\isacharparenleft}{\kern0pt}{\isasymlambda}\ X{\isacharcolon}{\kern0pt}{\isacharcolon}{\kern0pt}ABSSensor{\isachardot}{\kern0pt}\ {\isacharparenleft}{\kern0pt}{\isacharparenleft}{\kern0pt}P\ X{\isacharparenright}{\kern0pt}\ {\isachardot}{\kern0pt}oclIsKindOf{\isacharparenleft}{\kern0pt}ABSSensor{\isacharparenright}{\kern0pt}{\isacharparenright}{\kern0pt}{\isacharparenright}{\kern0pt}{\isachardoublequoteclose}\isadelimproof
\endisadelimproof
\isanewline}%
\SNIP{lemma:cp-OclIsKindOfABSSensor-ABSSensor-ABSSensor-3}{%
\isadelimproof
\ \ \endisadelimproof
\isatagproof
\isakeywordONE{unfolding}\isamarkupfalse%
\ OclIsKindOf\isactrlsub A\isactrlsub B\isactrlsub S\isactrlsub S\isactrlsub e\isactrlsub n\isactrlsub s\isactrlsub o\isactrlsub r{\isacharunderscore}{\kern0pt}ABSSensor%
\endisatagproof
\isanewline}%
\SNIP{lemma:cp-OclIsKindOfABSSensor-ABSSensor-ABSSensor-4}{%
\isatagproof
\ \ \isakeywordONE{by}\isamarkupfalse%
\ {\isacharparenleft}{\kern0pt}rule\ cpI{\isadigit{1}}{\isacharcomma}{\kern0pt}\ safe{\isacharparenright}{\kern0pt}\endisatagproof
\isadelimproof
\endisadelimproof
}%
\SNIP{lemma:cp-OclIsKindOfBrakeCaliper-BrakeCaliper-BrakeCaliper-0}{%
\setisabellecontext{Brake{\isacharunderscore}{\kern0pt}System}%
\isakeywordONE{lemma}\isamarkupfalse%
\ cp{\isacharunderscore}{\kern0pt}OclIsKindOf\isactrlsub B\isactrlsub r\isactrlsub a\isactrlsub k\isactrlsub e\isactrlsub C\isactrlsub a\isactrlsub l\isactrlsub i\isactrlsub p\isactrlsub e\isactrlsub r{\isacharunderscore}{\kern0pt}BrakeCaliper{\isacharunderscore}{\kern0pt}BrakeCaliper{\isacharcolon}{\kern0pt}\isanewline}%
\SNIP{lemma:cp-OclIsKindOfBrakeCaliper-BrakeCaliper-BrakeCaliper-1}{%
\ \ \isakeywordTWO{fixes}\ P\ {\isacharcolon}{\kern0pt}{\isacharcolon}{\kern0pt}\ {\isachardoublequoteopen}BrakeCaliper\ {\isasymRightarrow}\ BrakeCaliper{\isachardoublequoteclose}\isanewline}%
\SNIP{lemma:cp-OclIsKindOfBrakeCaliper-BrakeCaliper-BrakeCaliper-2}{%
\ \ \isakeywordTWO{shows}\ {\isachardoublequoteopen}cp\ P\ {\isasymLongrightarrow}\ cp{\isacharparenleft}{\kern0pt}{\isasymlambda}\ X{\isacharcolon}{\kern0pt}{\isacharcolon}{\kern0pt}BrakeCaliper{\isachardot}{\kern0pt}\ {\isacharparenleft}{\kern0pt}{\isacharparenleft}{\kern0pt}P\ X{\isacharparenright}{\kern0pt}\ {\isachardot}{\kern0pt}oclIsKindOf{\isacharparenleft}{\kern0pt}BrakeCaliper{\isacharparenright}{\kern0pt}{\isacharparenright}{\kern0pt}{\isacharparenright}{\kern0pt}{\isachardoublequoteclose}\isadelimproof
\endisadelimproof
\isanewline}%
\SNIP{lemma:cp-OclIsKindOfBrakeCaliper-BrakeCaliper-BrakeCaliper-3}{%
\isadelimproof
\ \ \endisadelimproof
\isatagproof
\isakeywordONE{unfolding}\isamarkupfalse%
\ OclIsKindOf\isactrlsub B\isactrlsub r\isactrlsub a\isactrlsub k\isactrlsub e\isactrlsub C\isactrlsub a\isactrlsub l\isactrlsub i\isactrlsub p\isactrlsub e\isactrlsub r{\isacharunderscore}{\kern0pt}BrakeCaliper%
\endisatagproof
\isanewline}%
\SNIP{lemma:cp-OclIsKindOfBrakeCaliper-BrakeCaliper-BrakeCaliper-4}{%
\isatagproof
\ \ \isakeywordONE{by}\isamarkupfalse%
\ {\isacharparenleft}{\kern0pt}rule\ cpI{\isadigit{1}}{\isacharcomma}{\kern0pt}\ safe{\isacharparenright}{\kern0pt}\endisatagproof
\isadelimproof
\endisadelimproof
}%
\SNIP{lemma:cp-OclIsKindOfBrakeHose-BrakeHose-BrakeHose-0}{%
\setisabellecontext{Brake{\isacharunderscore}{\kern0pt}System}%
\isakeywordONE{lemma}\isamarkupfalse%
\ cp{\isacharunderscore}{\kern0pt}OclIsKindOf\isactrlsub B\isactrlsub r\isactrlsub a\isactrlsub k\isactrlsub e\isactrlsub H\isactrlsub o\isactrlsub s\isactrlsub e{\isacharunderscore}{\kern0pt}BrakeHose{\isacharunderscore}{\kern0pt}BrakeHose{\isacharcolon}{\kern0pt}\isanewline}%
\SNIP{lemma:cp-OclIsKindOfBrakeHose-BrakeHose-BrakeHose-1}{%
\ \ \isakeywordTWO{fixes}\ P\ {\isacharcolon}{\kern0pt}{\isacharcolon}{\kern0pt}\ {\isachardoublequoteopen}BrakeHose\ {\isasymRightarrow}\ BrakeHose{\isachardoublequoteclose}\isanewline}%
\SNIP{lemma:cp-OclIsKindOfBrakeHose-BrakeHose-BrakeHose-2}{%
\ \ \isakeywordTWO{shows}\ {\isachardoublequoteopen}cp\ P\ {\isasymLongrightarrow}\ cp{\isacharparenleft}{\kern0pt}{\isasymlambda}\ X{\isacharcolon}{\kern0pt}{\isacharcolon}{\kern0pt}BrakeHose{\isachardot}{\kern0pt}\ {\isacharparenleft}{\kern0pt}{\isacharparenleft}{\kern0pt}P\ X{\isacharparenright}{\kern0pt}\ {\isachardot}{\kern0pt}oclIsKindOf{\isacharparenleft}{\kern0pt}BrakeHose{\isacharparenright}{\kern0pt}{\isacharparenright}{\kern0pt}{\isacharparenright}{\kern0pt}{\isachardoublequoteclose}\isadelimproof
\endisadelimproof
\isanewline}%
\SNIP{lemma:cp-OclIsKindOfBrakeHose-BrakeHose-BrakeHose-3}{%
\isadelimproof
\ \ \endisadelimproof
\isatagproof
\isakeywordONE{unfolding}\isamarkupfalse%
\ OclIsKindOf\isactrlsub B\isactrlsub r\isactrlsub a\isactrlsub k\isactrlsub e\isactrlsub H\isactrlsub o\isactrlsub s\isactrlsub e{\isacharunderscore}{\kern0pt}BrakeHose%
\endisatagproof
\isanewline}%
\SNIP{lemma:cp-OclIsKindOfBrakeHose-BrakeHose-BrakeHose-4}{%
\isatagproof
\ \ \isakeywordONE{by}\isamarkupfalse%
\ {\isacharparenleft}{\kern0pt}rule\ cpI{\isadigit{1}}{\isacharcomma}{\kern0pt}\ safe{\isacharparenright}{\kern0pt}\endisatagproof
\isadelimproof
\endisadelimproof
}%
\SNIP{lemma:cp-OclIsKindOfBrakeDisk-BrakeDisk-BrakeDisk-0}{%
\setisabellecontext{Brake{\isacharunderscore}{\kern0pt}System}%
\isakeywordONE{lemma}\isamarkupfalse%
\ cp{\isacharunderscore}{\kern0pt}OclIsKindOf\isactrlsub B\isactrlsub r\isactrlsub a\isactrlsub k\isactrlsub e\isactrlsub D\isactrlsub i\isactrlsub s\isactrlsub k{\isacharunderscore}{\kern0pt}BrakeDisk{\isacharunderscore}{\kern0pt}BrakeDisk{\isacharcolon}{\kern0pt}\isanewline}%
\SNIP{lemma:cp-OclIsKindOfBrakeDisk-BrakeDisk-BrakeDisk-1}{%
\ \ \isakeywordTWO{fixes}\ P\ {\isacharcolon}{\kern0pt}{\isacharcolon}{\kern0pt}\ {\isachardoublequoteopen}BrakeDisk\ {\isasymRightarrow}\ BrakeDisk{\isachardoublequoteclose}\isanewline}%
\SNIP{lemma:cp-OclIsKindOfBrakeDisk-BrakeDisk-BrakeDisk-2}{%
\ \ \isakeywordTWO{shows}\ {\isachardoublequoteopen}cp\ P\ {\isasymLongrightarrow}\ cp{\isacharparenleft}{\kern0pt}{\isasymlambda}\ X{\isacharcolon}{\kern0pt}{\isacharcolon}{\kern0pt}BrakeDisk{\isachardot}{\kern0pt}\ {\isacharparenleft}{\kern0pt}{\isacharparenleft}{\kern0pt}P\ X{\isacharparenright}{\kern0pt}\ {\isachardot}{\kern0pt}oclIsKindOf{\isacharparenleft}{\kern0pt}BrakeDisk{\isacharparenright}{\kern0pt}{\isacharparenright}{\kern0pt}{\isacharparenright}{\kern0pt}{\isachardoublequoteclose}\isadelimproof
\endisadelimproof
\isanewline}%
\SNIP{lemma:cp-OclIsKindOfBrakeDisk-BrakeDisk-BrakeDisk-3}{%
\isadelimproof
\ \ \endisadelimproof
\isatagproof
\isakeywordONE{unfolding}\isamarkupfalse%
\ OclIsKindOf\isactrlsub B\isactrlsub r\isactrlsub a\isactrlsub k\isactrlsub e\isactrlsub D\isactrlsub i\isactrlsub s\isactrlsub k{\isacharunderscore}{\kern0pt}BrakeDisk%
\endisatagproof
\isanewline}%
\SNIP{lemma:cp-OclIsKindOfBrakeDisk-BrakeDisk-BrakeDisk-4}{%
\isatagproof
\ \ \isakeywordONE{by}\isamarkupfalse%
\ {\isacharparenleft}{\kern0pt}rule\ cpI{\isadigit{1}}{\isacharcomma}{\kern0pt}\ safe{\isacharparenright}{\kern0pt}\endisatagproof
\isadelimproof
\endisadelimproof
}%
\SNIP{lemma:cp-OclIsKindOfBrakePad-BrakePad-BrakePad-0}{%
\setisabellecontext{Brake{\isacharunderscore}{\kern0pt}System}%
\isakeywordONE{lemma}\isamarkupfalse%
\ cp{\isacharunderscore}{\kern0pt}OclIsKindOf\isactrlsub B\isactrlsub r\isactrlsub a\isactrlsub k\isactrlsub e\isactrlsub P\isactrlsub a\isactrlsub d{\isacharunderscore}{\kern0pt}BrakePad{\isacharunderscore}{\kern0pt}BrakePad{\isacharcolon}{\kern0pt}\isanewline}%
\SNIP{lemma:cp-OclIsKindOfBrakePad-BrakePad-BrakePad-1}{%
\ \ \isakeywordTWO{fixes}\ P\ {\isacharcolon}{\kern0pt}{\isacharcolon}{\kern0pt}\ {\isachardoublequoteopen}BrakePad\ {\isasymRightarrow}\ BrakePad{\isachardoublequoteclose}\isanewline}%
\SNIP{lemma:cp-OclIsKindOfBrakePad-BrakePad-BrakePad-2}{%
\ \ \isakeywordTWO{shows}\ {\isachardoublequoteopen}cp\ P\ {\isasymLongrightarrow}\ cp{\isacharparenleft}{\kern0pt}{\isasymlambda}\ X{\isacharcolon}{\kern0pt}{\isacharcolon}{\kern0pt}BrakePad{\isachardot}{\kern0pt}\ {\isacharparenleft}{\kern0pt}{\isacharparenleft}{\kern0pt}P\ X{\isacharparenright}{\kern0pt}\ {\isachardot}{\kern0pt}oclIsKindOf{\isacharparenleft}{\kern0pt}BrakePad{\isacharparenright}{\kern0pt}{\isacharparenright}{\kern0pt}{\isacharparenright}{\kern0pt}{\isachardoublequoteclose}\isadelimproof
\endisadelimproof
\isanewline}%
\SNIP{lemma:cp-OclIsKindOfBrakePad-BrakePad-BrakePad-3}{%
\isadelimproof
\ \ \endisadelimproof
\isatagproof
\isakeywordONE{unfolding}\isamarkupfalse%
\ OclIsKindOf\isactrlsub B\isactrlsub r\isactrlsub a\isactrlsub k\isactrlsub e\isactrlsub P\isactrlsub a\isactrlsub d{\isacharunderscore}{\kern0pt}BrakePad%
\endisatagproof
\isanewline}%
\SNIP{lemma:cp-OclIsKindOfBrakePad-BrakePad-BrakePad-4}{%
\isatagproof
\ \ \isakeywordONE{by}\isamarkupfalse%
\ {\isacharparenleft}{\kern0pt}rule\ cpI{\isadigit{1}}{\isacharcomma}{\kern0pt}\ safe{\isacharparenright}{\kern0pt}\endisatagproof
\isadelimproof
\endisadelimproof
}%
\SNIP{lemma:cp-OclIsKindOfCAD-Model-CAD-Model-CAD-Model-0}{%
\setisabellecontext{Brake{\isacharunderscore}{\kern0pt}System}%
\isakeywordONE{lemma}\isamarkupfalse%
\ cp{\isacharunderscore}{\kern0pt}OclIsKindOf\isactrlsub C\isactrlsub A\isactrlsub D\isactrlsub {\isacharunderscore}{\kern0pt}\isactrlsub M\isactrlsub o\isactrlsub d\isactrlsub e\isactrlsub l{\isacharunderscore}{\kern0pt}CAD{\isacharunderscore}{\kern0pt}Model{\isacharunderscore}{\kern0pt}CAD{\isacharunderscore}{\kern0pt}Model{\isacharcolon}{\kern0pt}\isanewline}%
\SNIP{lemma:cp-OclIsKindOfCAD-Model-CAD-Model-CAD-Model-1}{%
\ \ \isakeywordTWO{fixes}\ P\ {\isacharcolon}{\kern0pt}{\isacharcolon}{\kern0pt}\ {\isachardoublequoteopen}CAD{\isacharunderscore}{\kern0pt}Model\ {\isasymRightarrow}\ CAD{\isacharunderscore}{\kern0pt}Model{\isachardoublequoteclose}\isanewline}%
\SNIP{lemma:cp-OclIsKindOfCAD-Model-CAD-Model-CAD-Model-2}{%
\ \ \isakeywordTWO{shows}\ {\isachardoublequoteopen}cp\ P\ {\isasymLongrightarrow}\ cp{\isacharparenleft}{\kern0pt}{\isasymlambda}\ X{\isacharcolon}{\kern0pt}{\isacharcolon}{\kern0pt}CAD{\isacharunderscore}{\kern0pt}Model{\isachardot}{\kern0pt}\ {\isacharparenleft}{\kern0pt}{\isacharparenleft}{\kern0pt}P\ X{\isacharparenright}{\kern0pt}\ {\isachardot}{\kern0pt}oclIsKindOf{\isacharparenleft}{\kern0pt}CAD{\isacharunderscore}{\kern0pt}Model{\isacharparenright}{\kern0pt}{\isacharparenright}{\kern0pt}{\isacharparenright}{\kern0pt}{\isachardoublequoteclose}\isadelimproof
\endisadelimproof
\isanewline}%
\SNIP{lemma:cp-OclIsKindOfCAD-Model-CAD-Model-CAD-Model-3}{%
\isadelimproof
\ \ \endisadelimproof
\isatagproof
\isakeywordONE{unfolding}\isamarkupfalse%
\ OclIsKindOf\isactrlsub C\isactrlsub A\isactrlsub D\isactrlsub {\isacharunderscore}{\kern0pt}\isactrlsub M\isactrlsub o\isactrlsub d\isactrlsub e\isactrlsub l{\isacharunderscore}{\kern0pt}CAD{\isacharunderscore}{\kern0pt}Model%
\endisatagproof
\isanewline}%
\SNIP{lemma:cp-OclIsKindOfCAD-Model-CAD-Model-CAD-Model-4}{%
\isatagproof
\ \ \isakeywordONE{by}\isamarkupfalse%
\ {\isacharparenleft}{\kern0pt}rule\ cpI{\isadigit{1}}{\isacharcomma}{\kern0pt}\ safe{\isacharparenright}{\kern0pt}\endisatagproof
\isadelimproof
\endisadelimproof
}%
\SNIP{lemma:cp-OclIsKindOfNamespace-Namespace-Namespace-0}{%
\setisabellecontext{Brake{\isacharunderscore}{\kern0pt}System}%
\isakeywordONE{lemma}\isamarkupfalse%
\ cp{\isacharunderscore}{\kern0pt}OclIsKindOf\isactrlsub N\isactrlsub a\isactrlsub m\isactrlsub e\isactrlsub s\isactrlsub p\isactrlsub a\isactrlsub c\isactrlsub e{\isacharunderscore}{\kern0pt}Namespace{\isacharunderscore}{\kern0pt}Namespace{\isacharcolon}{\kern0pt}\isanewline}%
\SNIP{lemma:cp-OclIsKindOfNamespace-Namespace-Namespace-1}{%
\ \ \isakeywordTWO{fixes}\ P\ {\isacharcolon}{\kern0pt}{\isacharcolon}{\kern0pt}\ {\isachardoublequoteopen}Namespace\ {\isasymRightarrow}\ Namespace{\isachardoublequoteclose}\isanewline}%
\SNIP{lemma:cp-OclIsKindOfNamespace-Namespace-Namespace-2}{%
\ \ \isakeywordTWO{shows}\ {\isachardoublequoteopen}cp\ P\ {\isasymLongrightarrow}\ cp{\isacharparenleft}{\kern0pt}{\isasymlambda}\ X{\isacharcolon}{\kern0pt}{\isacharcolon}{\kern0pt}Namespace{\isachardot}{\kern0pt}\ {\isacharparenleft}{\kern0pt}{\isacharparenleft}{\kern0pt}P\ X{\isacharparenright}{\kern0pt}\ {\isachardot}{\kern0pt}oclIsKindOf{\isacharparenleft}{\kern0pt}Namespace{\isacharparenright}{\kern0pt}{\isacharparenright}{\kern0pt}{\isacharparenright}{\kern0pt}{\isachardoublequoteclose}\isadelimproof
\endisadelimproof
\isanewline}%
\SNIP{lemma:cp-OclIsKindOfNamespace-Namespace-Namespace-3}{%
\isadelimproof
\ \ \endisadelimproof
\isatagproof
\isakeywordONE{unfolding}\isamarkupfalse%
\ OclIsKindOf\isactrlsub N\isactrlsub a\isactrlsub m\isactrlsub e\isactrlsub s\isactrlsub p\isactrlsub a\isactrlsub c\isactrlsub e{\isacharunderscore}{\kern0pt}Namespace%
\endisatagproof
\isanewline}%
\SNIP{lemma:cp-OclIsKindOfNamespace-Namespace-Namespace-4}{%
\isatagproof
\ \ \isakeywordONE{by}\isamarkupfalse%
\ {\isacharparenleft}{\kern0pt}rule\ cpI{\isadigit{1}}{\isacharcomma}{\kern0pt}\ safe{\isacharparenright}{\kern0pt}\endisatagproof
\isadelimproof
\endisadelimproof
}%
\SNIP{lemma:cp-OclIsKindOfParameter-Parameter-Parameter-0}{%
\setisabellecontext{Brake{\isacharunderscore}{\kern0pt}System}%
\isakeywordONE{lemma}\isamarkupfalse%
\ cp{\isacharunderscore}{\kern0pt}OclIsKindOf\isactrlsub P\isactrlsub a\isactrlsub r\isactrlsub a\isactrlsub m\isactrlsub e\isactrlsub t\isactrlsub e\isactrlsub r{\isacharunderscore}{\kern0pt}Parameter{\isacharunderscore}{\kern0pt}Parameter{\isacharcolon}{\kern0pt}\isanewline}%
\SNIP{lemma:cp-OclIsKindOfParameter-Parameter-Parameter-1}{%
\ \ \isakeywordTWO{fixes}\ P\ {\isacharcolon}{\kern0pt}{\isacharcolon}{\kern0pt}\ {\isachardoublequoteopen}Parameter\ {\isasymRightarrow}\ Parameter{\isachardoublequoteclose}\isanewline}%
\SNIP{lemma:cp-OclIsKindOfParameter-Parameter-Parameter-2}{%
\ \ \isakeywordTWO{shows}\ {\isachardoublequoteopen}cp\ P\ {\isasymLongrightarrow}\ cp{\isacharparenleft}{\kern0pt}{\isasymlambda}\ X{\isacharcolon}{\kern0pt}{\isacharcolon}{\kern0pt}Parameter{\isachardot}{\kern0pt}\ {\isacharparenleft}{\kern0pt}{\isacharparenleft}{\kern0pt}P\ X{\isacharparenright}{\kern0pt}\ {\isachardot}{\kern0pt}oclIsKindOf{\isacharparenleft}{\kern0pt}Parameter{\isacharparenright}{\kern0pt}{\isacharparenright}{\kern0pt}{\isacharparenright}{\kern0pt}{\isachardoublequoteclose}\isadelimproof
\endisadelimproof
\isanewline}%
\SNIP{lemma:cp-OclIsKindOfParameter-Parameter-Parameter-3}{%
\isadelimproof
\ \ \endisadelimproof
\isatagproof
\isakeywordONE{unfolding}\isamarkupfalse%
\ OclIsKindOf\isactrlsub P\isactrlsub a\isactrlsub r\isactrlsub a\isactrlsub m\isactrlsub e\isactrlsub t\isactrlsub e\isactrlsub r{\isacharunderscore}{\kern0pt}Parameter%
\endisatagproof
\isanewline}%
\SNIP{lemma:cp-OclIsKindOfParameter-Parameter-Parameter-4}{%
\isatagproof
\ \ \isakeywordONE{by}\isamarkupfalse%
\ {\isacharparenleft}{\kern0pt}rule\ cpI{\isadigit{1}}{\isacharcomma}{\kern0pt}\ safe{\isacharparenright}{\kern0pt}\endisatagproof
\isadelimproof
\endisadelimproof
}%
\SNIP{lemma:cp-OclIsKindOfNumericParameter-NumericParameter-NumericParameter-0}{%
\setisabellecontext{Brake{\isacharunderscore}{\kern0pt}System}%
\isakeywordONE{lemma}\isamarkupfalse%
\ cp{\isacharunderscore}{\kern0pt}OclIsKindOf\isactrlsub N\isactrlsub u\isactrlsub m\isactrlsub e\isactrlsub r\isactrlsub i\isactrlsub c\isactrlsub P\isactrlsub a\isactrlsub r\isactrlsub a\isactrlsub m\isactrlsub e\isactrlsub t\isactrlsub e\isactrlsub r{\isacharunderscore}{\kern0pt}NumericParameter{\isacharunderscore}{\kern0pt}NumericParameter{\isacharcolon}{\kern0pt}\isanewline}%
\SNIP{lemma:cp-OclIsKindOfNumericParameter-NumericParameter-NumericParameter-1}{%
\ \ \isakeywordTWO{fixes}\ P\ {\isacharcolon}{\kern0pt}{\isacharcolon}{\kern0pt}\ {\isachardoublequoteopen}NumericParameter\ {\isasymRightarrow}\ NumericParameter{\isachardoublequoteclose}\isanewline}%
\SNIP{lemma:cp-OclIsKindOfNumericParameter-NumericParameter-NumericParameter-2}{%
\ \ \isakeywordTWO{shows}\ {\isachardoublequoteopen}cp\ P\ {\isasymLongrightarrow}\ cp{\isacharparenleft}{\kern0pt}{\isasymlambda}\ X{\isacharcolon}{\kern0pt}{\isacharcolon}{\kern0pt}NumericParameter{\isachardot}{\kern0pt}\ {\isacharparenleft}{\kern0pt}{\isacharparenleft}{\kern0pt}P\ X{\isacharparenright}{\kern0pt}\ {\isachardot}{\kern0pt}oclIsKindOf{\isacharparenleft}{\kern0pt}NumericParameter{\isacharparenright}{\kern0pt}{\isacharparenright}{\kern0pt}{\isacharparenright}{\kern0pt}{\isachardoublequoteclose}\isadelimproof
\endisadelimproof
\isanewline}%
\SNIP{lemma:cp-OclIsKindOfNumericParameter-NumericParameter-NumericParameter-3}{%
\isadelimproof
\ \ \endisadelimproof
\isatagproof
\isakeywordONE{unfolding}\isamarkupfalse%
\ OclIsKindOf\isactrlsub N\isactrlsub u\isactrlsub m\isactrlsub e\isactrlsub r\isactrlsub i\isactrlsub c\isactrlsub P\isactrlsub a\isactrlsub r\isactrlsub a\isactrlsub m\isactrlsub e\isactrlsub t\isactrlsub e\isactrlsub r{\isacharunderscore}{\kern0pt}NumericParameter%
\endisatagproof
\isanewline}%
\SNIP{lemma:cp-OclIsKindOfNumericParameter-NumericParameter-NumericParameter-4}{%
\isatagproof
\ \ \isakeywordONE{by}\isamarkupfalse%
\ {\isacharparenleft}{\kern0pt}rule\ cpI{\isadigit{1}}{\isacharcomma}{\kern0pt}\ safe{\isacharparenright}{\kern0pt}\endisatagproof
\isadelimproof
\endisadelimproof
}%
\SNIP{lemma:cp-OclIsKindOfStringParameter-StringParameter-StringParameter-0}{%
\setisabellecontext{Brake{\isacharunderscore}{\kern0pt}System}%
\isakeywordONE{lemma}\isamarkupfalse%
\ cp{\isacharunderscore}{\kern0pt}OclIsKindOf\isactrlsub S\isactrlsub t\isactrlsub r\isactrlsub i\isactrlsub n\isactrlsub g\isactrlsub P\isactrlsub a\isactrlsub r\isactrlsub a\isactrlsub m\isactrlsub e\isactrlsub t\isactrlsub e\isactrlsub r{\isacharunderscore}{\kern0pt}StringParameter{\isacharunderscore}{\kern0pt}StringParameter{\isacharcolon}{\kern0pt}\isanewline}%
\SNIP{lemma:cp-OclIsKindOfStringParameter-StringParameter-StringParameter-1}{%
\ \ \isakeywordTWO{fixes}\ P\ {\isacharcolon}{\kern0pt}{\isacharcolon}{\kern0pt}\ {\isachardoublequoteopen}StringParameter\ {\isasymRightarrow}\ StringParameter{\isachardoublequoteclose}\isanewline}%
\SNIP{lemma:cp-OclIsKindOfStringParameter-StringParameter-StringParameter-2}{%
\ \ \isakeywordTWO{shows}\ {\isachardoublequoteopen}cp\ P\ {\isasymLongrightarrow}\ cp{\isacharparenleft}{\kern0pt}{\isasymlambda}\ X{\isacharcolon}{\kern0pt}{\isacharcolon}{\kern0pt}StringParameter{\isachardot}{\kern0pt}\ {\isacharparenleft}{\kern0pt}{\isacharparenleft}{\kern0pt}P\ X{\isacharparenright}{\kern0pt}\ {\isachardot}{\kern0pt}oclIsKindOf{\isacharparenleft}{\kern0pt}StringParameter{\isacharparenright}{\kern0pt}{\isacharparenright}{\kern0pt}{\isacharparenright}{\kern0pt}{\isachardoublequoteclose}\isadelimproof
\endisadelimproof
\isanewline}%
\SNIP{lemma:cp-OclIsKindOfStringParameter-StringParameter-StringParameter-3}{%
\isadelimproof
\ \ \endisadelimproof
\isatagproof
\isakeywordONE{unfolding}\isamarkupfalse%
\ OclIsKindOf\isactrlsub S\isactrlsub t\isactrlsub r\isactrlsub i\isactrlsub n\isactrlsub g\isactrlsub P\isactrlsub a\isactrlsub r\isactrlsub a\isactrlsub m\isactrlsub e\isactrlsub t\isactrlsub e\isactrlsub r{\isacharunderscore}{\kern0pt}StringParameter%
\endisatagproof
\isanewline}%
\SNIP{lemma:cp-OclIsKindOfStringParameter-StringParameter-StringParameter-4}{%
\isatagproof
\ \ \isakeywordONE{by}\isamarkupfalse%
\ {\isacharparenleft}{\kern0pt}rule\ cpI{\isadigit{1}}{\isacharcomma}{\kern0pt}\ safe{\isacharparenright}{\kern0pt}\endisatagproof
\isadelimproof
\endisadelimproof
}%
\SNIP{lemma:cp-OclIsKindOfBooleanParameter-BooleanParameter-BooleanParameter-0}{%
\setisabellecontext{Brake{\isacharunderscore}{\kern0pt}System}%
\isakeywordONE{lemma}\isamarkupfalse%
\ cp{\isacharunderscore}{\kern0pt}OclIsKindOf\isactrlsub B\isactrlsub o\isactrlsub o\isactrlsub l\isactrlsub e\isactrlsub a\isactrlsub n\isactrlsub P\isactrlsub a\isactrlsub r\isactrlsub a\isactrlsub m\isactrlsub e\isactrlsub t\isactrlsub e\isactrlsub r{\isacharunderscore}{\kern0pt}BooleanParameter{\isacharunderscore}{\kern0pt}BooleanParameter{\isacharcolon}{\kern0pt}\isanewline}%
\SNIP{lemma:cp-OclIsKindOfBooleanParameter-BooleanParameter-BooleanParameter-1}{%
\ \ \isakeywordTWO{fixes}\ P\ {\isacharcolon}{\kern0pt}{\isacharcolon}{\kern0pt}\ {\isachardoublequoteopen}BooleanParameter\ {\isasymRightarrow}\ BooleanParameter{\isachardoublequoteclose}\isanewline}%
\SNIP{lemma:cp-OclIsKindOfBooleanParameter-BooleanParameter-BooleanParameter-2}{%
\ \ \isakeywordTWO{shows}\ {\isachardoublequoteopen}cp\ P\ {\isasymLongrightarrow}\ cp{\isacharparenleft}{\kern0pt}{\isasymlambda}\ X{\isacharcolon}{\kern0pt}{\isacharcolon}{\kern0pt}BooleanParameter{\isachardot}{\kern0pt}\ {\isacharparenleft}{\kern0pt}{\isacharparenleft}{\kern0pt}P\ X{\isacharparenright}{\kern0pt}\ {\isachardot}{\kern0pt}oclIsKindOf{\isacharparenleft}{\kern0pt}BooleanParameter{\isacharparenright}{\kern0pt}{\isacharparenright}{\kern0pt}{\isacharparenright}{\kern0pt}{\isachardoublequoteclose}\isadelimproof
\endisadelimproof
\isanewline}%
\SNIP{lemma:cp-OclIsKindOfBooleanParameter-BooleanParameter-BooleanParameter-3}{%
\isadelimproof
\ \ \endisadelimproof
\isatagproof
\isakeywordONE{unfolding}\isamarkupfalse%
\ OclIsKindOf\isactrlsub B\isactrlsub o\isactrlsub o\isactrlsub l\isactrlsub e\isactrlsub a\isactrlsub n\isactrlsub P\isactrlsub a\isactrlsub r\isactrlsub a\isactrlsub m\isactrlsub e\isactrlsub t\isactrlsub e\isactrlsub r{\isacharunderscore}{\kern0pt}BooleanParameter%
\endisatagproof
\isanewline}%
\SNIP{lemma:cp-OclIsKindOfBooleanParameter-BooleanParameter-BooleanParameter-4}{%
\isatagproof
\ \ \isakeywordONE{by}\isamarkupfalse%
\ {\isacharparenleft}{\kern0pt}rule\ cpI{\isadigit{1}}{\isacharcomma}{\kern0pt}\ safe{\isacharparenright}{\kern0pt}\endisatagproof
\isadelimproof
\endisadelimproof
}%
\SNIP{lemmas:--0}{%
\setisabellecontext{Brake{\isacharunderscore}{\kern0pt}System}%
\isakeywordONE{lemmas}\isamarkupfalse%
\ {\isacharbrackleft}{\kern0pt}simp{\isacharbrackright}{\kern0pt}\ {\isacharequal}{\kern0pt}\isanewline}%
\SNIP{lemmas:--1}{%
\ \ cp{\isacharunderscore}{\kern0pt}OclIsKindOf\isactrlsub B\isactrlsub r\isactrlsub a\isactrlsub k\isactrlsub e\isactrlsub S\isactrlsub y\isactrlsub s\isactrlsub t\isactrlsub e\isactrlsub m{\isacharunderscore}{\kern0pt}BrakeSystem{\isacharunderscore}{\kern0pt}BrakeSystem\isanewline}%
\SNIP{lemmas:--2}{%
\ \ cp{\isacharunderscore}{\kern0pt}OclIsKindOf\isactrlsub B\isactrlsub r\isactrlsub a\isactrlsub k\isactrlsub e\isactrlsub C\isactrlsub o\isactrlsub m\isactrlsub p\isactrlsub o\isactrlsub n\isactrlsub e\isactrlsub n\isactrlsub t{\isacharunderscore}{\kern0pt}BrakeComponent{\isacharunderscore}{\kern0pt}BrakeComponent\isanewline}%
\SNIP{lemmas:--3}{%
\ \ cp{\isacharunderscore}{\kern0pt}OclIsKindOf\isactrlsub A\isactrlsub B\isactrlsub S\isactrlsub S\isactrlsub e\isactrlsub n\isactrlsub s\isactrlsub o\isactrlsub r{\isacharunderscore}{\kern0pt}ABSSensor{\isacharunderscore}{\kern0pt}ABSSensor\isanewline}%
\SNIP{lemmas:--4}{%
\ \ cp{\isacharunderscore}{\kern0pt}OclIsKindOf\isactrlsub B\isactrlsub r\isactrlsub a\isactrlsub k\isactrlsub e\isactrlsub C\isactrlsub a\isactrlsub l\isactrlsub i\isactrlsub p\isactrlsub e\isactrlsub r{\isacharunderscore}{\kern0pt}BrakeCaliper{\isacharunderscore}{\kern0pt}BrakeCaliper\isanewline}%
\SNIP{lemmas:--5}{%
\ \ cp{\isacharunderscore}{\kern0pt}OclIsKindOf\isactrlsub B\isactrlsub r\isactrlsub a\isactrlsub k\isactrlsub e\isactrlsub H\isactrlsub o\isactrlsub s\isactrlsub e{\isacharunderscore}{\kern0pt}BrakeHose{\isacharunderscore}{\kern0pt}BrakeHose\isanewline}%
\SNIP{lemmas:--6}{%
\ \ cp{\isacharunderscore}{\kern0pt}OclIsKindOf\isactrlsub B\isactrlsub r\isactrlsub a\isactrlsub k\isactrlsub e\isactrlsub D\isactrlsub i\isactrlsub s\isactrlsub k{\isacharunderscore}{\kern0pt}BrakeDisk{\isacharunderscore}{\kern0pt}BrakeDisk\isanewline}%
\SNIP{lemmas:--7}{%
\ \ cp{\isacharunderscore}{\kern0pt}OclIsKindOf\isactrlsub B\isactrlsub r\isactrlsub a\isactrlsub k\isactrlsub e\isactrlsub P\isactrlsub a\isactrlsub d{\isacharunderscore}{\kern0pt}BrakePad{\isacharunderscore}{\kern0pt}BrakePad\isanewline}%
\SNIP{lemmas:--8}{%
\ \ cp{\isacharunderscore}{\kern0pt}OclIsKindOf\isactrlsub C\isactrlsub A\isactrlsub D\isactrlsub {\isacharunderscore}{\kern0pt}\isactrlsub M\isactrlsub o\isactrlsub d\isactrlsub e\isactrlsub l{\isacharunderscore}{\kern0pt}CAD{\isacharunderscore}{\kern0pt}Model{\isacharunderscore}{\kern0pt}CAD{\isacharunderscore}{\kern0pt}Model\isanewline}%
\SNIP{lemmas:--9}{%
\ \ cp{\isacharunderscore}{\kern0pt}OclIsKindOf\isactrlsub N\isactrlsub a\isactrlsub m\isactrlsub e\isactrlsub s\isactrlsub p\isactrlsub a\isactrlsub c\isactrlsub e{\isacharunderscore}{\kern0pt}Namespace{\isacharunderscore}{\kern0pt}Namespace\isanewline}%
\SNIP{lemmas:--10}{%
\ \ cp{\isacharunderscore}{\kern0pt}OclIsKindOf\isactrlsub P\isactrlsub a\isactrlsub r\isactrlsub a\isactrlsub m\isactrlsub e\isactrlsub t\isactrlsub e\isactrlsub r{\isacharunderscore}{\kern0pt}Parameter{\isacharunderscore}{\kern0pt}Parameter\isanewline}%
\SNIP{lemmas:--11}{%
\ \ cp{\isacharunderscore}{\kern0pt}OclIsKindOf\isactrlsub N\isactrlsub u\isactrlsub m\isactrlsub e\isactrlsub r\isactrlsub i\isactrlsub c\isactrlsub P\isactrlsub a\isactrlsub r\isactrlsub a\isactrlsub m\isactrlsub e\isactrlsub t\isactrlsub e\isactrlsub r{\isacharunderscore}{\kern0pt}NumericParameter{\isacharunderscore}{\kern0pt}NumericParameter\isanewline}%
\SNIP{lemmas:--12}{%
\ \ cp{\isacharunderscore}{\kern0pt}OclIsKindOf\isactrlsub S\isactrlsub t\isactrlsub r\isactrlsub i\isactrlsub n\isactrlsub g\isactrlsub P\isactrlsub a\isactrlsub r\isactrlsub a\isactrlsub m\isactrlsub e\isactrlsub t\isactrlsub e\isactrlsub r{\isacharunderscore}{\kern0pt}StringParameter{\isacharunderscore}{\kern0pt}StringParameter\isanewline}%
\SNIP{lemmas:--13}{%
\ \ cp{\isacharunderscore}{\kern0pt}OclIsKindOf\isactrlsub B\isactrlsub o\isactrlsub o\isactrlsub l\isactrlsub e\isactrlsub a\isactrlsub n\isactrlsub P\isactrlsub a\isactrlsub r\isactrlsub a\isactrlsub m\isactrlsub e\isactrlsub t\isactrlsub e\isactrlsub r{\isacharunderscore}{\kern0pt}BooleanParameter{\isacharunderscore}{\kern0pt}BooleanParameter}%
\SNIP{subsubsection:dc8f54-0}{%
\setisabellecontext{Brake{\isacharunderscore}{\kern0pt}System}%
\isadelimdocument
\endisadelimdocument
\isatagdocument
Execution with Invalid or Null as Argument\isamarkuptrue%
\endisatagdocument
\isadelimdocument
\endisadelimdocument
}%
\SNIP{lemma:OclIsKindOfBrakeSystem-BrakeSystem-strict1-0}{%
\setisabellecontext{Brake{\isacharunderscore}{\kern0pt}System}%
\isakeywordONE{lemma}\isamarkupfalse%
\ OclIsKindOf\isactrlsub B\isactrlsub r\isactrlsub a\isactrlsub k\isactrlsub e\isactrlsub S\isactrlsub y\isactrlsub s\isactrlsub t\isactrlsub e\isactrlsub m{\isacharunderscore}{\kern0pt}BrakeSystem{\isacharunderscore}{\kern0pt}strict{\isadigit{1}}{\isacharbrackleft}{\kern0pt}simp{\isacharbrackright}{\kern0pt}{\isacharcolon}{\kern0pt}\isanewline}%
\SNIP{lemma:OclIsKindOfBrakeSystem-BrakeSystem-strict1-1}{%
\ \ {\isachardoublequoteopen}{\isacharparenleft}{\kern0pt}invalid{\isacharcolon}{\kern0pt}{\isacharcolon}{\kern0pt}BrakeSystem{\isacharparenright}{\kern0pt}\ {\isachardot}{\kern0pt}oclIsKindOf{\isacharparenleft}{\kern0pt}BrakeSystem{\isacharparenright}{\kern0pt}\ {\isacharequal}{\kern0pt}\ invalid{\isachardoublequoteclose}\isadelimproof
\endisadelimproof
\isanewline}%
\SNIP{lemma:OclIsKindOfBrakeSystem-BrakeSystem-strict1-2}{%
\isadelimproof
\ \ \endisadelimproof
\isatagproof
\isakeywordONE{unfolding}\isamarkupfalse%
\ invalid{\isacharunderscore}{\kern0pt}def\ bot{\isacharunderscore}{\kern0pt}option{\isacharunderscore}{\kern0pt}def\ OclIsKindOf\isactrlsub B\isactrlsub r\isactrlsub a\isactrlsub k\isactrlsub e\isactrlsub S\isactrlsub y\isactrlsub s\isactrlsub t\isactrlsub e\isactrlsub m{\isacharunderscore}{\kern0pt}BrakeSystem%
\endisatagproof
\isanewline}%
\SNIP{lemma:OclIsKindOfBrakeSystem-BrakeSystem-strict1-3}{%
\isatagproof
\ \ \isakeywordONE{by}\isamarkupfalse%
\ simp\endisatagproof
\isadelimproof
\endisadelimproof
}%
\SNIP{lemma:OclIsKindOfBrakeComponent-BrakeComponent-strict1-0}{%
\setisabellecontext{Brake{\isacharunderscore}{\kern0pt}System}%
\isakeywordONE{lemma}\isamarkupfalse%
\ OclIsKindOf\isactrlsub B\isactrlsub r\isactrlsub a\isactrlsub k\isactrlsub e\isactrlsub C\isactrlsub o\isactrlsub m\isactrlsub p\isactrlsub o\isactrlsub n\isactrlsub e\isactrlsub n\isactrlsub t{\isacharunderscore}{\kern0pt}BrakeComponent{\isacharunderscore}{\kern0pt}strict{\isadigit{1}}{\isacharbrackleft}{\kern0pt}simp{\isacharbrackright}{\kern0pt}{\isacharcolon}{\kern0pt}\isanewline}%
\SNIP{lemma:OclIsKindOfBrakeComponent-BrakeComponent-strict1-1}{%
\ \ {\isachardoublequoteopen}{\isacharparenleft}{\kern0pt}invalid{\isacharcolon}{\kern0pt}{\isacharcolon}{\kern0pt}BrakeComponent{\isacharparenright}{\kern0pt}\ {\isachardot}{\kern0pt}oclIsKindOf{\isacharparenleft}{\kern0pt}BrakeComponent{\isacharparenright}{\kern0pt}\ {\isacharequal}{\kern0pt}\ invalid{\isachardoublequoteclose}\isadelimproof
\endisadelimproof
\isanewline}%
\SNIP{lemma:OclIsKindOfBrakeComponent-BrakeComponent-strict1-2}{%
\isadelimproof
\ \ \endisadelimproof
\isatagproof
\isakeywordONE{unfolding}\isamarkupfalse%
\ invalid{\isacharunderscore}{\kern0pt}def\ bot{\isacharunderscore}{\kern0pt}option{\isacharunderscore}{\kern0pt}def\ OclIsKindOf\isactrlsub B\isactrlsub r\isactrlsub a\isactrlsub k\isactrlsub e\isactrlsub C\isactrlsub o\isactrlsub m\isactrlsub p\isactrlsub o\isactrlsub n\isactrlsub e\isactrlsub n\isactrlsub t{\isacharunderscore}{\kern0pt}BrakeComponent%
\endisatagproof
\isanewline}%
\SNIP{lemma:OclIsKindOfBrakeComponent-BrakeComponent-strict1-3}{%
\isatagproof
\ \ \isakeywordONE{by}\isamarkupfalse%
\ simp\endisatagproof
\isadelimproof
\endisadelimproof
}%
\SNIP{lemma:OclIsKindOfABSSensor-ABSSensor-strict1-0}{%
\setisabellecontext{Brake{\isacharunderscore}{\kern0pt}System}%
\isakeywordONE{lemma}\isamarkupfalse%
\ OclIsKindOf\isactrlsub A\isactrlsub B\isactrlsub S\isactrlsub S\isactrlsub e\isactrlsub n\isactrlsub s\isactrlsub o\isactrlsub r{\isacharunderscore}{\kern0pt}ABSSensor{\isacharunderscore}{\kern0pt}strict{\isadigit{1}}{\isacharbrackleft}{\kern0pt}simp{\isacharbrackright}{\kern0pt}{\isacharcolon}{\kern0pt}\isanewline}%
\SNIP{lemma:OclIsKindOfABSSensor-ABSSensor-strict1-1}{%
\ \ {\isachardoublequoteopen}{\isacharparenleft}{\kern0pt}invalid{\isacharcolon}{\kern0pt}{\isacharcolon}{\kern0pt}ABSSensor{\isacharparenright}{\kern0pt}\ {\isachardot}{\kern0pt}oclIsKindOf{\isacharparenleft}{\kern0pt}ABSSensor{\isacharparenright}{\kern0pt}\ {\isacharequal}{\kern0pt}\ invalid{\isachardoublequoteclose}\isadelimproof
\endisadelimproof
\isanewline}%
\SNIP{lemma:OclIsKindOfABSSensor-ABSSensor-strict1-2}{%
\isadelimproof
\ \ \endisadelimproof
\isatagproof
\isakeywordONE{unfolding}\isamarkupfalse%
\ invalid{\isacharunderscore}{\kern0pt}def\ bot{\isacharunderscore}{\kern0pt}option{\isacharunderscore}{\kern0pt}def\ OclIsKindOf\isactrlsub A\isactrlsub B\isactrlsub S\isactrlsub S\isactrlsub e\isactrlsub n\isactrlsub s\isactrlsub o\isactrlsub r{\isacharunderscore}{\kern0pt}ABSSensor%
\endisatagproof
\isanewline}%
\SNIP{lemma:OclIsKindOfABSSensor-ABSSensor-strict1-3}{%
\isatagproof
\ \ \isakeywordONE{by}\isamarkupfalse%
\ simp\endisatagproof
\isadelimproof
\endisadelimproof
}%
\SNIP{lemma:OclIsKindOfBrakeCaliper-BrakeCaliper-strict1-0}{%
\setisabellecontext{Brake{\isacharunderscore}{\kern0pt}System}%
\isakeywordONE{lemma}\isamarkupfalse%
\ OclIsKindOf\isactrlsub B\isactrlsub r\isactrlsub a\isactrlsub k\isactrlsub e\isactrlsub C\isactrlsub a\isactrlsub l\isactrlsub i\isactrlsub p\isactrlsub e\isactrlsub r{\isacharunderscore}{\kern0pt}BrakeCaliper{\isacharunderscore}{\kern0pt}strict{\isadigit{1}}{\isacharbrackleft}{\kern0pt}simp{\isacharbrackright}{\kern0pt}{\isacharcolon}{\kern0pt}\isanewline}%
\SNIP{lemma:OclIsKindOfBrakeCaliper-BrakeCaliper-strict1-1}{%
\ \ {\isachardoublequoteopen}{\isacharparenleft}{\kern0pt}invalid{\isacharcolon}{\kern0pt}{\isacharcolon}{\kern0pt}BrakeCaliper{\isacharparenright}{\kern0pt}\ {\isachardot}{\kern0pt}oclIsKindOf{\isacharparenleft}{\kern0pt}BrakeCaliper{\isacharparenright}{\kern0pt}\ {\isacharequal}{\kern0pt}\ invalid{\isachardoublequoteclose}\isadelimproof
\endisadelimproof
\isanewline}%
\SNIP{lemma:OclIsKindOfBrakeCaliper-BrakeCaliper-strict1-2}{%
\isadelimproof
\ \ \endisadelimproof
\isatagproof
\isakeywordONE{unfolding}\isamarkupfalse%
\ invalid{\isacharunderscore}{\kern0pt}def\ bot{\isacharunderscore}{\kern0pt}option{\isacharunderscore}{\kern0pt}def\ OclIsKindOf\isactrlsub B\isactrlsub r\isactrlsub a\isactrlsub k\isactrlsub e\isactrlsub C\isactrlsub a\isactrlsub l\isactrlsub i\isactrlsub p\isactrlsub e\isactrlsub r{\isacharunderscore}{\kern0pt}BrakeCaliper%
\endisatagproof
\isanewline}%
\SNIP{lemma:OclIsKindOfBrakeCaliper-BrakeCaliper-strict1-3}{%
\isatagproof
\ \ \isakeywordONE{by}\isamarkupfalse%
\ simp\endisatagproof
\isadelimproof
\endisadelimproof
}%
\SNIP{lemma:OclIsKindOfBrakeHose-BrakeHose-strict1-0}{%
\setisabellecontext{Brake{\isacharunderscore}{\kern0pt}System}%
\isakeywordONE{lemma}\isamarkupfalse%
\ OclIsKindOf\isactrlsub B\isactrlsub r\isactrlsub a\isactrlsub k\isactrlsub e\isactrlsub H\isactrlsub o\isactrlsub s\isactrlsub e{\isacharunderscore}{\kern0pt}BrakeHose{\isacharunderscore}{\kern0pt}strict{\isadigit{1}}{\isacharbrackleft}{\kern0pt}simp{\isacharbrackright}{\kern0pt}{\isacharcolon}{\kern0pt}\isanewline}%
\SNIP{lemma:OclIsKindOfBrakeHose-BrakeHose-strict1-1}{%
\ \ {\isachardoublequoteopen}{\isacharparenleft}{\kern0pt}invalid{\isacharcolon}{\kern0pt}{\isacharcolon}{\kern0pt}BrakeHose{\isacharparenright}{\kern0pt}\ {\isachardot}{\kern0pt}oclIsKindOf{\isacharparenleft}{\kern0pt}BrakeHose{\isacharparenright}{\kern0pt}\ {\isacharequal}{\kern0pt}\ invalid{\isachardoublequoteclose}\isadelimproof
\endisadelimproof
\isanewline}%
\SNIP{lemma:OclIsKindOfBrakeHose-BrakeHose-strict1-2}{%
\isadelimproof
\ \ \endisadelimproof
\isatagproof
\isakeywordONE{unfolding}\isamarkupfalse%
\ invalid{\isacharunderscore}{\kern0pt}def\ bot{\isacharunderscore}{\kern0pt}option{\isacharunderscore}{\kern0pt}def\ OclIsKindOf\isactrlsub B\isactrlsub r\isactrlsub a\isactrlsub k\isactrlsub e\isactrlsub H\isactrlsub o\isactrlsub s\isactrlsub e{\isacharunderscore}{\kern0pt}BrakeHose%
\endisatagproof
\isanewline}%
\SNIP{lemma:OclIsKindOfBrakeHose-BrakeHose-strict1-3}{%
\isatagproof
\ \ \isakeywordONE{by}\isamarkupfalse%
\ simp\endisatagproof
\isadelimproof
\endisadelimproof
}%
\SNIP{lemma:OclIsKindOfBrakeDisk-BrakeDisk-strict1-0}{%
\setisabellecontext{Brake{\isacharunderscore}{\kern0pt}System}%
\isakeywordONE{lemma}\isamarkupfalse%
\ OclIsKindOf\isactrlsub B\isactrlsub r\isactrlsub a\isactrlsub k\isactrlsub e\isactrlsub D\isactrlsub i\isactrlsub s\isactrlsub k{\isacharunderscore}{\kern0pt}BrakeDisk{\isacharunderscore}{\kern0pt}strict{\isadigit{1}}{\isacharbrackleft}{\kern0pt}simp{\isacharbrackright}{\kern0pt}{\isacharcolon}{\kern0pt}\isanewline}%
\SNIP{lemma:OclIsKindOfBrakeDisk-BrakeDisk-strict1-1}{%
\ \ {\isachardoublequoteopen}{\isacharparenleft}{\kern0pt}invalid{\isacharcolon}{\kern0pt}{\isacharcolon}{\kern0pt}BrakeDisk{\isacharparenright}{\kern0pt}\ {\isachardot}{\kern0pt}oclIsKindOf{\isacharparenleft}{\kern0pt}BrakeDisk{\isacharparenright}{\kern0pt}\ {\isacharequal}{\kern0pt}\ invalid{\isachardoublequoteclose}\isadelimproof
\endisadelimproof
\isanewline}%
\SNIP{lemma:OclIsKindOfBrakeDisk-BrakeDisk-strict1-2}{%
\isadelimproof
\ \ \endisadelimproof
\isatagproof
\isakeywordONE{unfolding}\isamarkupfalse%
\ invalid{\isacharunderscore}{\kern0pt}def\ bot{\isacharunderscore}{\kern0pt}option{\isacharunderscore}{\kern0pt}def\ OclIsKindOf\isactrlsub B\isactrlsub r\isactrlsub a\isactrlsub k\isactrlsub e\isactrlsub D\isactrlsub i\isactrlsub s\isactrlsub k{\isacharunderscore}{\kern0pt}BrakeDisk%
\endisatagproof
\isanewline}%
\SNIP{lemma:OclIsKindOfBrakeDisk-BrakeDisk-strict1-3}{%
\isatagproof
\ \ \isakeywordONE{by}\isamarkupfalse%
\ simp\endisatagproof
\isadelimproof
\endisadelimproof
}%
\SNIP{lemma:OclIsKindOfBrakePad-BrakePad-strict1-0}{%
\setisabellecontext{Brake{\isacharunderscore}{\kern0pt}System}%
\isakeywordONE{lemma}\isamarkupfalse%
\ OclIsKindOf\isactrlsub B\isactrlsub r\isactrlsub a\isactrlsub k\isactrlsub e\isactrlsub P\isactrlsub a\isactrlsub d{\isacharunderscore}{\kern0pt}BrakePad{\isacharunderscore}{\kern0pt}strict{\isadigit{1}}{\isacharbrackleft}{\kern0pt}simp{\isacharbrackright}{\kern0pt}{\isacharcolon}{\kern0pt}\isanewline}%
\SNIP{lemma:OclIsKindOfBrakePad-BrakePad-strict1-1}{%
\ \ {\isachardoublequoteopen}{\isacharparenleft}{\kern0pt}invalid{\isacharcolon}{\kern0pt}{\isacharcolon}{\kern0pt}BrakePad{\isacharparenright}{\kern0pt}\ {\isachardot}{\kern0pt}oclIsKindOf{\isacharparenleft}{\kern0pt}BrakePad{\isacharparenright}{\kern0pt}\ {\isacharequal}{\kern0pt}\ invalid{\isachardoublequoteclose}\isadelimproof
\endisadelimproof
\isanewline}%
\SNIP{lemma:OclIsKindOfBrakePad-BrakePad-strict1-2}{%
\isadelimproof
\ \ \endisadelimproof
\isatagproof
\isakeywordONE{unfolding}\isamarkupfalse%
\ invalid{\isacharunderscore}{\kern0pt}def\ bot{\isacharunderscore}{\kern0pt}option{\isacharunderscore}{\kern0pt}def\ OclIsKindOf\isactrlsub B\isactrlsub r\isactrlsub a\isactrlsub k\isactrlsub e\isactrlsub P\isactrlsub a\isactrlsub d{\isacharunderscore}{\kern0pt}BrakePad%
\endisatagproof
\isanewline}%
\SNIP{lemma:OclIsKindOfBrakePad-BrakePad-strict1-3}{%
\isatagproof
\ \ \isakeywordONE{by}\isamarkupfalse%
\ simp\endisatagproof
\isadelimproof
\endisadelimproof
}%
\SNIP{lemma:OclIsKindOfCAD-Model-CAD-Model-strict1-0}{%
\setisabellecontext{Brake{\isacharunderscore}{\kern0pt}System}%
\isakeywordONE{lemma}\isamarkupfalse%
\ OclIsKindOf\isactrlsub C\isactrlsub A\isactrlsub D\isactrlsub {\isacharunderscore}{\kern0pt}\isactrlsub M\isactrlsub o\isactrlsub d\isactrlsub e\isactrlsub l{\isacharunderscore}{\kern0pt}CAD{\isacharunderscore}{\kern0pt}Model{\isacharunderscore}{\kern0pt}strict{\isadigit{1}}{\isacharbrackleft}{\kern0pt}simp{\isacharbrackright}{\kern0pt}{\isacharcolon}{\kern0pt}\isanewline}%
\SNIP{lemma:OclIsKindOfCAD-Model-CAD-Model-strict1-1}{%
\ \ {\isachardoublequoteopen}{\isacharparenleft}{\kern0pt}invalid{\isacharcolon}{\kern0pt}{\isacharcolon}{\kern0pt}CAD{\isacharunderscore}{\kern0pt}Model{\isacharparenright}{\kern0pt}\ {\isachardot}{\kern0pt}oclIsKindOf{\isacharparenleft}{\kern0pt}CAD{\isacharunderscore}{\kern0pt}Model{\isacharparenright}{\kern0pt}\ {\isacharequal}{\kern0pt}\ invalid{\isachardoublequoteclose}\isadelimproof
\endisadelimproof
\isanewline}%
\SNIP{lemma:OclIsKindOfCAD-Model-CAD-Model-strict1-2}{%
\isadelimproof
\ \ \endisadelimproof
\isatagproof
\isakeywordONE{unfolding}\isamarkupfalse%
\ invalid{\isacharunderscore}{\kern0pt}def\ bot{\isacharunderscore}{\kern0pt}option{\isacharunderscore}{\kern0pt}def\ OclIsKindOf\isactrlsub C\isactrlsub A\isactrlsub D\isactrlsub {\isacharunderscore}{\kern0pt}\isactrlsub M\isactrlsub o\isactrlsub d\isactrlsub e\isactrlsub l{\isacharunderscore}{\kern0pt}CAD{\isacharunderscore}{\kern0pt}Model%
\endisatagproof
\isanewline}%
\SNIP{lemma:OclIsKindOfCAD-Model-CAD-Model-strict1-3}{%
\isatagproof
\ \ \isakeywordONE{by}\isamarkupfalse%
\ simp\endisatagproof
\isadelimproof
\endisadelimproof
}%
\SNIP{lemma:OclIsKindOfNamespace-Namespace-strict1-0}{%
\setisabellecontext{Brake{\isacharunderscore}{\kern0pt}System}%
\isakeywordONE{lemma}\isamarkupfalse%
\ OclIsKindOf\isactrlsub N\isactrlsub a\isactrlsub m\isactrlsub e\isactrlsub s\isactrlsub p\isactrlsub a\isactrlsub c\isactrlsub e{\isacharunderscore}{\kern0pt}Namespace{\isacharunderscore}{\kern0pt}strict{\isadigit{1}}{\isacharbrackleft}{\kern0pt}simp{\isacharbrackright}{\kern0pt}{\isacharcolon}{\kern0pt}\isanewline}%
\SNIP{lemma:OclIsKindOfNamespace-Namespace-strict1-1}{%
\ \ {\isachardoublequoteopen}{\isacharparenleft}{\kern0pt}invalid{\isacharcolon}{\kern0pt}{\isacharcolon}{\kern0pt}Namespace{\isacharparenright}{\kern0pt}\ {\isachardot}{\kern0pt}oclIsKindOf{\isacharparenleft}{\kern0pt}Namespace{\isacharparenright}{\kern0pt}\ {\isacharequal}{\kern0pt}\ invalid{\isachardoublequoteclose}\isadelimproof
\endisadelimproof
\isanewline}%
\SNIP{lemma:OclIsKindOfNamespace-Namespace-strict1-2}{%
\isadelimproof
\ \ \endisadelimproof
\isatagproof
\isakeywordONE{unfolding}\isamarkupfalse%
\ invalid{\isacharunderscore}{\kern0pt}def\ bot{\isacharunderscore}{\kern0pt}option{\isacharunderscore}{\kern0pt}def\ OclIsKindOf\isactrlsub N\isactrlsub a\isactrlsub m\isactrlsub e\isactrlsub s\isactrlsub p\isactrlsub a\isactrlsub c\isactrlsub e{\isacharunderscore}{\kern0pt}Namespace%
\endisatagproof
\isanewline}%
\SNIP{lemma:OclIsKindOfNamespace-Namespace-strict1-3}{%
\isatagproof
\ \ \isakeywordONE{by}\isamarkupfalse%
\ simp\endisatagproof
\isadelimproof
\endisadelimproof
}%
\SNIP{lemma:OclIsKindOfParameter-Parameter-strict1-0}{%
\setisabellecontext{Brake{\isacharunderscore}{\kern0pt}System}%
\isakeywordONE{lemma}\isamarkupfalse%
\ OclIsKindOf\isactrlsub P\isactrlsub a\isactrlsub r\isactrlsub a\isactrlsub m\isactrlsub e\isactrlsub t\isactrlsub e\isactrlsub r{\isacharunderscore}{\kern0pt}Parameter{\isacharunderscore}{\kern0pt}strict{\isadigit{1}}{\isacharbrackleft}{\kern0pt}simp{\isacharbrackright}{\kern0pt}{\isacharcolon}{\kern0pt}\isanewline}%
\SNIP{lemma:OclIsKindOfParameter-Parameter-strict1-1}{%
\ \ {\isachardoublequoteopen}{\isacharparenleft}{\kern0pt}invalid{\isacharcolon}{\kern0pt}{\isacharcolon}{\kern0pt}Parameter{\isacharparenright}{\kern0pt}\ {\isachardot}{\kern0pt}oclIsKindOf{\isacharparenleft}{\kern0pt}Parameter{\isacharparenright}{\kern0pt}\ {\isacharequal}{\kern0pt}\ invalid{\isachardoublequoteclose}\isadelimproof
\endisadelimproof
\isanewline}%
\SNIP{lemma:OclIsKindOfParameter-Parameter-strict1-2}{%
\isadelimproof
\ \ \endisadelimproof
\isatagproof
\isakeywordONE{unfolding}\isamarkupfalse%
\ invalid{\isacharunderscore}{\kern0pt}def\ bot{\isacharunderscore}{\kern0pt}option{\isacharunderscore}{\kern0pt}def\ OclIsKindOf\isactrlsub P\isactrlsub a\isactrlsub r\isactrlsub a\isactrlsub m\isactrlsub e\isactrlsub t\isactrlsub e\isactrlsub r{\isacharunderscore}{\kern0pt}Parameter%
\endisatagproof
\isanewline}%
\SNIP{lemma:OclIsKindOfParameter-Parameter-strict1-3}{%
\isatagproof
\ \ \isakeywordONE{by}\isamarkupfalse%
\ simp\endisatagproof
\isadelimproof
\endisadelimproof
}%
\SNIP{lemma:OclIsKindOfNumericParameter-NumericParameter-strict1-0}{%
\setisabellecontext{Brake{\isacharunderscore}{\kern0pt}System}%
\isakeywordONE{lemma}\isamarkupfalse%
\ OclIsKindOf\isactrlsub N\isactrlsub u\isactrlsub m\isactrlsub e\isactrlsub r\isactrlsub i\isactrlsub c\isactrlsub P\isactrlsub a\isactrlsub r\isactrlsub a\isactrlsub m\isactrlsub e\isactrlsub t\isactrlsub e\isactrlsub r{\isacharunderscore}{\kern0pt}NumericParameter{\isacharunderscore}{\kern0pt}strict{\isadigit{1}}{\isacharbrackleft}{\kern0pt}simp{\isacharbrackright}{\kern0pt}{\isacharcolon}{\kern0pt}\isanewline}%
\SNIP{lemma:OclIsKindOfNumericParameter-NumericParameter-strict1-1}{%
\ \ {\isachardoublequoteopen}{\isacharparenleft}{\kern0pt}invalid{\isacharcolon}{\kern0pt}{\isacharcolon}{\kern0pt}NumericParameter{\isacharparenright}{\kern0pt}\ {\isachardot}{\kern0pt}oclIsKindOf{\isacharparenleft}{\kern0pt}NumericParameter{\isacharparenright}{\kern0pt}\ {\isacharequal}{\kern0pt}\ invalid{\isachardoublequoteclose}\isadelimproof
\endisadelimproof
\isanewline}%
\SNIP{lemma:OclIsKindOfNumericParameter-NumericParameter-strict1-2}{%
\isadelimproof
\ \ \endisadelimproof
\isatagproof
\isakeywordONE{unfolding}\isamarkupfalse%
\ invalid{\isacharunderscore}{\kern0pt}def\ bot{\isacharunderscore}{\kern0pt}option{\isacharunderscore}{\kern0pt}def\ OclIsKindOf\isactrlsub N\isactrlsub u\isactrlsub m\isactrlsub e\isactrlsub r\isactrlsub i\isactrlsub c\isactrlsub P\isactrlsub a\isactrlsub r\isactrlsub a\isactrlsub m\isactrlsub e\isactrlsub t\isactrlsub e\isactrlsub r{\isacharunderscore}{\kern0pt}NumericParameter%
\endisatagproof
\isanewline}%
\SNIP{lemma:OclIsKindOfNumericParameter-NumericParameter-strict1-3}{%
\isatagproof
\ \ \isakeywordONE{by}\isamarkupfalse%
\ simp\endisatagproof
\isadelimproof
\endisadelimproof
}%
\SNIP{lemma:OclIsKindOfStringParameter-StringParameter-strict1-0}{%
\setisabellecontext{Brake{\isacharunderscore}{\kern0pt}System}%
\isakeywordONE{lemma}\isamarkupfalse%
\ OclIsKindOf\isactrlsub S\isactrlsub t\isactrlsub r\isactrlsub i\isactrlsub n\isactrlsub g\isactrlsub P\isactrlsub a\isactrlsub r\isactrlsub a\isactrlsub m\isactrlsub e\isactrlsub t\isactrlsub e\isactrlsub r{\isacharunderscore}{\kern0pt}StringParameter{\isacharunderscore}{\kern0pt}strict{\isadigit{1}}{\isacharbrackleft}{\kern0pt}simp{\isacharbrackright}{\kern0pt}{\isacharcolon}{\kern0pt}\isanewline}%
\SNIP{lemma:OclIsKindOfStringParameter-StringParameter-strict1-1}{%
\ \ {\isachardoublequoteopen}{\isacharparenleft}{\kern0pt}invalid{\isacharcolon}{\kern0pt}{\isacharcolon}{\kern0pt}StringParameter{\isacharparenright}{\kern0pt}\ {\isachardot}{\kern0pt}oclIsKindOf{\isacharparenleft}{\kern0pt}StringParameter{\isacharparenright}{\kern0pt}\ {\isacharequal}{\kern0pt}\ invalid{\isachardoublequoteclose}\isadelimproof
\endisadelimproof
\isanewline}%
\SNIP{lemma:OclIsKindOfStringParameter-StringParameter-strict1-2}{%
\isadelimproof
\ \ \endisadelimproof
\isatagproof
\isakeywordONE{unfolding}\isamarkupfalse%
\ invalid{\isacharunderscore}{\kern0pt}def\ bot{\isacharunderscore}{\kern0pt}option{\isacharunderscore}{\kern0pt}def\ OclIsKindOf\isactrlsub S\isactrlsub t\isactrlsub r\isactrlsub i\isactrlsub n\isactrlsub g\isactrlsub P\isactrlsub a\isactrlsub r\isactrlsub a\isactrlsub m\isactrlsub e\isactrlsub t\isactrlsub e\isactrlsub r{\isacharunderscore}{\kern0pt}StringParameter%
\endisatagproof
\isanewline}%
\SNIP{lemma:OclIsKindOfStringParameter-StringParameter-strict1-3}{%
\isatagproof
\ \ \isakeywordONE{by}\isamarkupfalse%
\ simp\endisatagproof
\isadelimproof
\endisadelimproof
}%
\SNIP{lemma:OclIsKindOfBooleanParameter-BooleanParameter-strict1-0}{%
\setisabellecontext{Brake{\isacharunderscore}{\kern0pt}System}%
\isakeywordONE{lemma}\isamarkupfalse%
\ OclIsKindOf\isactrlsub B\isactrlsub o\isactrlsub o\isactrlsub l\isactrlsub e\isactrlsub a\isactrlsub n\isactrlsub P\isactrlsub a\isactrlsub r\isactrlsub a\isactrlsub m\isactrlsub e\isactrlsub t\isactrlsub e\isactrlsub r{\isacharunderscore}{\kern0pt}BooleanParameter{\isacharunderscore}{\kern0pt}strict{\isadigit{1}}{\isacharbrackleft}{\kern0pt}simp{\isacharbrackright}{\kern0pt}{\isacharcolon}{\kern0pt}\isanewline}%
\SNIP{lemma:OclIsKindOfBooleanParameter-BooleanParameter-strict1-1}{%
\ \ {\isachardoublequoteopen}{\isacharparenleft}{\kern0pt}invalid{\isacharcolon}{\kern0pt}{\isacharcolon}{\kern0pt}BooleanParameter{\isacharparenright}{\kern0pt}\ {\isachardot}{\kern0pt}oclIsKindOf{\isacharparenleft}{\kern0pt}BooleanParameter{\isacharparenright}{\kern0pt}\ {\isacharequal}{\kern0pt}\ invalid{\isachardoublequoteclose}\isadelimproof
\endisadelimproof
\isanewline}%
\SNIP{lemma:OclIsKindOfBooleanParameter-BooleanParameter-strict1-2}{%
\isadelimproof
\ \ \endisadelimproof
\isatagproof
\isakeywordONE{unfolding}\isamarkupfalse%
\ invalid{\isacharunderscore}{\kern0pt}def\ bot{\isacharunderscore}{\kern0pt}option{\isacharunderscore}{\kern0pt}def\ OclIsKindOf\isactrlsub B\isactrlsub o\isactrlsub o\isactrlsub l\isactrlsub e\isactrlsub a\isactrlsub n\isactrlsub P\isactrlsub a\isactrlsub r\isactrlsub a\isactrlsub m\isactrlsub e\isactrlsub t\isactrlsub e\isactrlsub r{\isacharunderscore}{\kern0pt}BooleanParameter%
\endisatagproof
\isanewline}%
\SNIP{lemma:OclIsKindOfBooleanParameter-BooleanParameter-strict1-3}{%
\isatagproof
\ \ \isakeywordONE{by}\isamarkupfalse%
\ simp\endisatagproof
\isadelimproof
\endisadelimproof
}%
\SNIP{subsection:1b39d3-0}{%
\setisabellecontext{Brake{\isacharunderscore}{\kern0pt}System}%
\isadelimdocument
\endisadelimdocument
\isatagdocument
OCL Usage of OclAllInstances\isamarkuptrue%
\endisatagdocument
\isadelimdocument
\endisadelimdocument
}%
\SNIP{definition:BrakeSystem-0}{%
\setisabellecontext{Brake{\isacharunderscore}{\kern0pt}System}%
\isakeywordONE{definition}\isamarkupfalse%
\ BrakeSystem\ {\isacharcolon}{\kern0pt}{\isacharcolon}{\kern0pt}\ {\isachardoublequoteopen}{\isasymAA}\ {\isasymRightarrow}\ {\isasymlangle}{\isasymT}\isactrlsub B\isactrlsub r\isactrlsub a\isactrlsub k\isactrlsub e\isactrlsub S\isactrlsub y\isactrlsub s\isactrlsub t\isactrlsub e\isactrlsub m{\isasymrangle}\isactrlsub {\isasymbottom}{\isachardoublequoteclose}\ \isakeywordTWO{where}\ {\isachardoublequoteopen}BrakeSystem\ {\isasymequiv}\ OclAsType\isactrlsub B\isactrlsub r\isactrlsub a\isactrlsub k\isactrlsub e\isactrlsub S\isactrlsub y\isactrlsub s\isactrlsub t\isactrlsub e\isactrlsub m{\isacharunderscore}{\kern0pt}{\isasymAA}{\isachardoublequoteclose}}%
\SNIP{definition:BrakeComponent-0}{%
\setisabellecontext{Brake{\isacharunderscore}{\kern0pt}System}%
\isakeywordONE{definition}\isamarkupfalse%
\ BrakeComponent\ {\isacharcolon}{\kern0pt}{\isacharcolon}{\kern0pt}\ {\isachardoublequoteopen}{\isasymAA}\ {\isasymRightarrow}\ {\isasymlangle}{\isasymT}\isactrlsub B\isactrlsub r\isactrlsub a\isactrlsub k\isactrlsub e\isactrlsub C\isactrlsub o\isactrlsub m\isactrlsub p\isactrlsub o\isactrlsub n\isactrlsub e\isactrlsub n\isactrlsub t{\isasymrangle}\isactrlsub {\isasymbottom}{\isachardoublequoteclose}\ \isakeywordTWO{where}\isanewline}%
\SNIP{definition:BrakeComponent-1}{%
\ \ {\isachardoublequoteopen}BrakeComponent\ {\isasymequiv}\ OclAsType\isactrlsub B\isactrlsub r\isactrlsub a\isactrlsub k\isactrlsub e\isactrlsub C\isactrlsub o\isactrlsub m\isactrlsub p\isactrlsub o\isactrlsub n\isactrlsub e\isactrlsub n\isactrlsub t{\isacharunderscore}{\kern0pt}{\isasymAA}{\isachardoublequoteclose}}%
\SNIP{definition:ABSSensor-0}{%
\setisabellecontext{Brake{\isacharunderscore}{\kern0pt}System}%
\isakeywordONE{definition}\isamarkupfalse%
\ ABSSensor\ {\isacharcolon}{\kern0pt}{\isacharcolon}{\kern0pt}\ {\isachardoublequoteopen}{\isasymAA}\ {\isasymRightarrow}\ {\isasymlangle}{\isasymT}\isactrlsub A\isactrlsub B\isactrlsub S\isactrlsub S\isactrlsub e\isactrlsub n\isactrlsub s\isactrlsub o\isactrlsub r{\isasymrangle}\isactrlsub {\isasymbottom}{\isachardoublequoteclose}\ \isakeywordTWO{where}\ {\isachardoublequoteopen}ABSSensor\ {\isasymequiv}\ OclAsType\isactrlsub A\isactrlsub B\isactrlsub S\isactrlsub S\isactrlsub e\isactrlsub n\isactrlsub s\isactrlsub o\isactrlsub r{\isacharunderscore}{\kern0pt}{\isasymAA}{\isachardoublequoteclose}}%
\SNIP{definition:BrakeCaliper-0}{%
\setisabellecontext{Brake{\isacharunderscore}{\kern0pt}System}%
\isakeywordONE{definition}\isamarkupfalse%
\ BrakeCaliper\ {\isacharcolon}{\kern0pt}{\isacharcolon}{\kern0pt}\ {\isachardoublequoteopen}{\isasymAA}\ {\isasymRightarrow}\ {\isasymlangle}{\isasymT}\isactrlsub B\isactrlsub r\isactrlsub a\isactrlsub k\isactrlsub e\isactrlsub C\isactrlsub a\isactrlsub l\isactrlsub i\isactrlsub p\isactrlsub e\isactrlsub r{\isasymrangle}\isactrlsub {\isasymbottom}{\isachardoublequoteclose}\ \isakeywordTWO{where}\ {\isachardoublequoteopen}BrakeCaliper\ {\isasymequiv}\ OclAsType\isactrlsub B\isactrlsub r\isactrlsub a\isactrlsub k\isactrlsub e\isactrlsub C\isactrlsub a\isactrlsub l\isactrlsub i\isactrlsub p\isactrlsub e\isactrlsub r{\isacharunderscore}{\kern0pt}{\isasymAA}{\isachardoublequoteclose}}%
\SNIP{definition:BrakeHose-0}{%
\setisabellecontext{Brake{\isacharunderscore}{\kern0pt}System}%
\isakeywordONE{definition}\isamarkupfalse%
\ BrakeHose\ {\isacharcolon}{\kern0pt}{\isacharcolon}{\kern0pt}\ {\isachardoublequoteopen}{\isasymAA}\ {\isasymRightarrow}\ {\isasymlangle}{\isasymT}\isactrlsub B\isactrlsub r\isactrlsub a\isactrlsub k\isactrlsub e\isactrlsub H\isactrlsub o\isactrlsub s\isactrlsub e{\isasymrangle}\isactrlsub {\isasymbottom}{\isachardoublequoteclose}\ \isakeywordTWO{where}\ {\isachardoublequoteopen}BrakeHose\ {\isasymequiv}\ OclAsType\isactrlsub B\isactrlsub r\isactrlsub a\isactrlsub k\isactrlsub e\isactrlsub H\isactrlsub o\isactrlsub s\isactrlsub e{\isacharunderscore}{\kern0pt}{\isasymAA}{\isachardoublequoteclose}}%
\SNIP{definition:BrakeDisk-0}{%
\setisabellecontext{Brake{\isacharunderscore}{\kern0pt}System}%
\isakeywordONE{definition}\isamarkupfalse%
\ BrakeDisk\ {\isacharcolon}{\kern0pt}{\isacharcolon}{\kern0pt}\ {\isachardoublequoteopen}{\isasymAA}\ {\isasymRightarrow}\ {\isasymlangle}{\isasymT}\isactrlsub B\isactrlsub r\isactrlsub a\isactrlsub k\isactrlsub e\isactrlsub D\isactrlsub i\isactrlsub s\isactrlsub k{\isasymrangle}\isactrlsub {\isasymbottom}{\isachardoublequoteclose}\ \isakeywordTWO{where}\ {\isachardoublequoteopen}BrakeDisk\ {\isasymequiv}\ OclAsType\isactrlsub B\isactrlsub r\isactrlsub a\isactrlsub k\isactrlsub e\isactrlsub D\isactrlsub i\isactrlsub s\isactrlsub k{\isacharunderscore}{\kern0pt}{\isasymAA}{\isachardoublequoteclose}}%
\SNIP{definition:BrakePad-0}{%
\setisabellecontext{Brake{\isacharunderscore}{\kern0pt}System}%
\isakeywordONE{definition}\isamarkupfalse%
\ BrakePad\ {\isacharcolon}{\kern0pt}{\isacharcolon}{\kern0pt}\ {\isachardoublequoteopen}{\isasymAA}\ {\isasymRightarrow}\ {\isasymlangle}{\isasymT}\isactrlsub B\isactrlsub r\isactrlsub a\isactrlsub k\isactrlsub e\isactrlsub P\isactrlsub a\isactrlsub d{\isasymrangle}\isactrlsub {\isasymbottom}{\isachardoublequoteclose}\ \isakeywordTWO{where}\ {\isachardoublequoteopen}BrakePad\ {\isasymequiv}\ OclAsType\isactrlsub B\isactrlsub r\isactrlsub a\isactrlsub k\isactrlsub e\isactrlsub P\isactrlsub a\isactrlsub d{\isacharunderscore}{\kern0pt}{\isasymAA}{\isachardoublequoteclose}}%
\SNIP{definition:CAD-Model-0}{%
\setisabellecontext{Brake{\isacharunderscore}{\kern0pt}System}%
\isakeywordONE{definition}\isamarkupfalse%
\ CAD{\isacharunderscore}{\kern0pt}Model\ {\isacharcolon}{\kern0pt}{\isacharcolon}{\kern0pt}\ {\isachardoublequoteopen}{\isasymAA}\ {\isasymRightarrow}\ {\isasymlangle}{\isasymT}\isactrlsub C\isactrlsub A\isactrlsub D\isactrlsub {\isacharunderscore}{\kern0pt}\isactrlsub M\isactrlsub o\isactrlsub d\isactrlsub e\isactrlsub l{\isasymrangle}\isactrlsub {\isasymbottom}{\isachardoublequoteclose}\ \isakeywordTWO{where}\ {\isachardoublequoteopen}CAD{\isacharunderscore}{\kern0pt}Model\ {\isasymequiv}\ OclAsType\isactrlsub C\isactrlsub A\isactrlsub D\isactrlsub {\isacharunderscore}{\kern0pt}\isactrlsub M\isactrlsub o\isactrlsub d\isactrlsub e\isactrlsub l{\isacharunderscore}{\kern0pt}{\isasymAA}{\isachardoublequoteclose}}%
\SNIP{definition:Namespace-0}{%
\setisabellecontext{Brake{\isacharunderscore}{\kern0pt}System}%
\isakeywordONE{definition}\isamarkupfalse%
\ Namespace\ {\isacharcolon}{\kern0pt}{\isacharcolon}{\kern0pt}\ {\isachardoublequoteopen}{\isasymAA}\ {\isasymRightarrow}\ {\isasymlangle}{\isasymT}\isactrlsub N\isactrlsub a\isactrlsub m\isactrlsub e\isactrlsub s\isactrlsub p\isactrlsub a\isactrlsub c\isactrlsub e{\isasymrangle}\isactrlsub {\isasymbottom}{\isachardoublequoteclose}\ \isakeywordTWO{where}\ {\isachardoublequoteopen}Namespace\ {\isasymequiv}\ OclAsType\isactrlsub N\isactrlsub a\isactrlsub m\isactrlsub e\isactrlsub s\isactrlsub p\isactrlsub a\isactrlsub c\isactrlsub e{\isacharunderscore}{\kern0pt}{\isasymAA}{\isachardoublequoteclose}}%
\SNIP{definition:Parameter-0}{%
\setisabellecontext{Brake{\isacharunderscore}{\kern0pt}System}%
\isakeywordONE{definition}\isamarkupfalse%
\ Parameter\ {\isacharcolon}{\kern0pt}{\isacharcolon}{\kern0pt}\ {\isachardoublequoteopen}{\isasymAA}\ {\isasymRightarrow}\ {\isasymlangle}{\isasymT}\isactrlsub P\isactrlsub a\isactrlsub r\isactrlsub a\isactrlsub m\isactrlsub e\isactrlsub t\isactrlsub e\isactrlsub r{\isasymrangle}\isactrlsub {\isasymbottom}{\isachardoublequoteclose}\ \isakeywordTWO{where}\ {\isachardoublequoteopen}Parameter\ {\isasymequiv}\ OclAsType\isactrlsub P\isactrlsub a\isactrlsub r\isactrlsub a\isactrlsub m\isactrlsub e\isactrlsub t\isactrlsub e\isactrlsub r{\isacharunderscore}{\kern0pt}{\isasymAA}{\isachardoublequoteclose}}%
\SNIP{definition:NumericParameter-0}{%
\setisabellecontext{Brake{\isacharunderscore}{\kern0pt}System}%
\isakeywordONE{definition}\isamarkupfalse%
\ NumericParameter\ {\isacharcolon}{\kern0pt}{\isacharcolon}{\kern0pt}\ {\isachardoublequoteopen}{\isasymAA}\ {\isasymRightarrow}\ {\isasymlangle}{\isasymT}\isactrlsub N\isactrlsub u\isactrlsub m\isactrlsub e\isactrlsub r\isactrlsub i\isactrlsub c\isactrlsub P\isactrlsub a\isactrlsub r\isactrlsub a\isactrlsub m\isactrlsub e\isactrlsub t\isactrlsub e\isactrlsub r{\isasymrangle}\isactrlsub {\isasymbottom}{\isachardoublequoteclose}\ \isakeywordTWO{where}\isanewline}%
\SNIP{definition:NumericParameter-1}{%
\ \ {\isachardoublequoteopen}NumericParameter\ {\isasymequiv}\ OclAsType\isactrlsub N\isactrlsub u\isactrlsub m\isactrlsub e\isactrlsub r\isactrlsub i\isactrlsub c\isactrlsub P\isactrlsub a\isactrlsub r\isactrlsub a\isactrlsub m\isactrlsub e\isactrlsub t\isactrlsub e\isactrlsub r{\isacharunderscore}{\kern0pt}{\isasymAA}{\isachardoublequoteclose}}%
\SNIP{definition:StringParameter-0}{%
\setisabellecontext{Brake{\isacharunderscore}{\kern0pt}System}%
\isakeywordONE{definition}\isamarkupfalse%
\ StringParameter\ {\isacharcolon}{\kern0pt}{\isacharcolon}{\kern0pt}\ {\isachardoublequoteopen}{\isasymAA}\ {\isasymRightarrow}\ {\isasymlangle}{\isasymT}\isactrlsub S\isactrlsub t\isactrlsub r\isactrlsub i\isactrlsub n\isactrlsub g\isactrlsub P\isactrlsub a\isactrlsub r\isactrlsub a\isactrlsub m\isactrlsub e\isactrlsub t\isactrlsub e\isactrlsub r{\isasymrangle}\isactrlsub {\isasymbottom}{\isachardoublequoteclose}\ \isakeywordTWO{where}\isanewline}%
\SNIP{definition:StringParameter-1}{%
\ \ {\isachardoublequoteopen}StringParameter\ {\isasymequiv}\ OclAsType\isactrlsub S\isactrlsub t\isactrlsub r\isactrlsub i\isactrlsub n\isactrlsub g\isactrlsub P\isactrlsub a\isactrlsub r\isactrlsub a\isactrlsub m\isactrlsub e\isactrlsub t\isactrlsub e\isactrlsub r{\isacharunderscore}{\kern0pt}{\isasymAA}{\isachardoublequoteclose}}%
\SNIP{definition:BooleanParameter-0}{%
\setisabellecontext{Brake{\isacharunderscore}{\kern0pt}System}%
\isakeywordONE{definition}\isamarkupfalse%
\ BooleanParameter\ {\isacharcolon}{\kern0pt}{\isacharcolon}{\kern0pt}\ {\isachardoublequoteopen}{\isasymAA}\ {\isasymRightarrow}\ {\isasymlangle}{\isasymT}\isactrlsub B\isactrlsub o\isactrlsub o\isactrlsub l\isactrlsub e\isactrlsub a\isactrlsub n\isactrlsub P\isactrlsub a\isactrlsub r\isactrlsub a\isactrlsub m\isactrlsub e\isactrlsub t\isactrlsub e\isactrlsub r{\isasymrangle}\isactrlsub {\isasymbottom}{\isachardoublequoteclose}\ \isakeywordTWO{where}\isanewline}%
\SNIP{definition:BooleanParameter-1}{%
\ \ {\isachardoublequoteopen}BooleanParameter\ {\isasymequiv}\ OclAsType\isactrlsub B\isactrlsub o\isactrlsub o\isactrlsub l\isactrlsub e\isactrlsub a\isactrlsub n\isactrlsub P\isactrlsub a\isactrlsub r\isactrlsub a\isactrlsub m\isactrlsub e\isactrlsub t\isactrlsub e\isactrlsub r{\isacharunderscore}{\kern0pt}{\isasymAA}{\isachardoublequoteclose}}%
\SNIP{lemmas:--0}{%
\setisabellecontext{Brake{\isacharunderscore}{\kern0pt}System}%
\isakeywordONE{lemmas}\isamarkupfalse%
\ {\isacharbrackleft}{\kern0pt}simp{\isacharbrackright}{\kern0pt}\ {\isacharequal}{\kern0pt}\isanewline}%
\SNIP{lemmas:--1}{%
\ \ BrakeSystem{\isacharunderscore}{\kern0pt}def\ BrakeComponent{\isacharunderscore}{\kern0pt}def\ ABSSensor{\isacharunderscore}{\kern0pt}def\ BrakeCaliper{\isacharunderscore}{\kern0pt}def\isanewline}%
\SNIP{lemmas:--2}{%
\ \ BrakeHose{\isacharunderscore}{\kern0pt}def\ BrakeDisk{\isacharunderscore}{\kern0pt}def\ BrakePad{\isacharunderscore}{\kern0pt}def\ CAD{\isacharunderscore}{\kern0pt}Model{\isacharunderscore}{\kern0pt}def\isanewline}%
\SNIP{lemmas:--3}{%
\ \ Namespace{\isacharunderscore}{\kern0pt}def\ Parameter{\isacharunderscore}{\kern0pt}def\ NumericParameter{\isacharunderscore}{\kern0pt}def\isanewline}%
\SNIP{lemmas:--4}{%
\ \ StringParameter{\isacharunderscore}{\kern0pt}def\ BooleanParameter{\isacharunderscore}{\kern0pt}def}%
\SNIP{subsubsection:9a7385-0}{%
\setisabellecontext{Brake{\isacharunderscore}{\kern0pt}System}%
\isadelimdocument
\endisadelimdocument
\isatagdocument
Auxiliary Lemmas\isamarkuptrue%
\endisatagdocument
\isadelimdocument
\endisadelimdocument
}%
\SNIP{lemma:OclAllInstances-genericBrakeSystem-exec-0}{%
\setisabellecontext{Brake{\isacharunderscore}{\kern0pt}System}%
\isakeywordONE{lemma}\isamarkupfalse%
\ OclAllInstances{\isacharunderscore}{\kern0pt}generic\isactrlsub B\isactrlsub r\isactrlsub a\isactrlsub k\isactrlsub e\isactrlsub S\isactrlsub y\isactrlsub s\isactrlsub t\isactrlsub e\isactrlsub m{\isacharunderscore}{\kern0pt}exec{\isacharcolon}{\kern0pt}\isanewline}%
\SNIP{lemma:OclAllInstances-genericBrakeSystem-exec-1}{%
\ \ \isakeywordTWO{fixes}\ pre{\isacharunderscore}{\kern0pt}post\ {\isacharcolon}{\kern0pt}{\isacharcolon}{\kern0pt}\ {\isachardoublequoteopen}{\isacharparenleft}{\kern0pt}{\isasymAA}{\isacharcomma}{\kern0pt}\ {\isasymAA}\ state{\isacharparenright}{\kern0pt}\ val{\isachardoublequoteclose}\isanewline}%
\SNIP{lemma:OclAllInstances-genericBrakeSystem-exec-2}{%
\ \ \isakeywordTWO{shows}\ {\isachardoublequoteopen}OclAllInstances{\isacharunderscore}{\kern0pt}generic\ pre{\isacharunderscore}{\kern0pt}post\ BrakeSystem\ {\isacharequal}{\kern0pt}\isanewline}%
\SNIP{lemma:OclAllInstances-genericBrakeSystem-exec-3}{%
\ \ \ \ \ \ \ \ \ \ {\isacharparenleft}{\kern0pt}{\isasymlambda}\ {\isasymtau}\ {\isacharcolon}{\kern0pt}{\isacharcolon}{\kern0pt}\ {\isasymAA}\ st{\isachardot}{\kern0pt}\ Abs{\isacharunderscore}{\kern0pt}Set\isactrlsub b\isactrlsub a\isactrlsub s\isactrlsub e\ {\isasymlfloor}{\isasymlfloor}Some\ {\isacharbackquote}{\kern0pt}\ BrakeSystem\ {\isacharbackquote}{\kern0pt}\ ran\ {\isacharparenleft}{\kern0pt}heap\ {\isacharparenleft}{\kern0pt}pre{\isacharunderscore}{\kern0pt}post\ {\isasymtau}{\isacharparenright}{\kern0pt}{\isacharparenright}{\kern0pt}{\isasymrfloor}{\isasymrfloor}{\isacharparenright}{\kern0pt}{\isachardoublequoteclose}\isanewline}%
\SNIP{lemma:OclAllInstances-genericBrakeSystem-exec-4}{%
\isadelimproof
\endisadelimproof
\isatagproof
\isakeywordONE{proof}\isamarkupfalse%
\ {\isacharminus}{\kern0pt}%
\endisatagproof
\isanewline}%
\SNIP{lemma:OclAllInstances-genericBrakeSystem-exec-5}{%
\isatagproof
\ \ \isakeywordONE{let}\isamarkupfalse%
\ {\isacharquery}{\kern0pt}S{\isadigit{1}}\ {\isacharequal}{\kern0pt}\ {\isachardoublequoteopen}{\isasymlambda}\ {\isasymtau}\ {\isacharcolon}{\kern0pt}{\isacharcolon}{\kern0pt}\ {\isasymAA}\ st{\isachardot}{\kern0pt}\ BrakeSystem\ {\isacharbackquote}{\kern0pt}\ ran\ {\isacharparenleft}{\kern0pt}heap\ {\isacharparenleft}{\kern0pt}pre{\isacharunderscore}{\kern0pt}post\ {\isasymtau}{\isacharparenright}{\kern0pt}{\isacharparenright}{\kern0pt}{\isachardoublequoteclose}%
\endisatagproof
\isanewline}%
\SNIP{lemma:OclAllInstances-genericBrakeSystem-exec-6}{%
\isatagproof
\ \ \isakeywordONE{let}\isamarkupfalse%
\ {\isacharquery}{\kern0pt}S{\isadigit{2}}\ {\isacharequal}{\kern0pt}\ {\isachardoublequoteopen}{\isasymlambda}\ {\isasymtau}\ {\isacharcolon}{\kern0pt}{\isacharcolon}{\kern0pt}\ {\isasymAA}\ st{\isachardot}{\kern0pt}\ {\isacharquery}{\kern0pt}S{\isadigit{1}}\ {\isasymtau}\ {\isacharminus}{\kern0pt}\ {\isacharbraceleft}{\kern0pt}None{\isacharbraceright}{\kern0pt}{\isachardoublequoteclose}%
\endisatagproof
\isanewline}%
\SNIP{lemma:OclAllInstances-genericBrakeSystem-exec-7}{%
\isatagproof
\ \ \isakeywordONE{have}\isamarkupfalse%
\ B{\isacharcolon}{\kern0pt}\ {\isachardoublequoteopen}{\isasymAnd}\ {\isasymtau}\ {\isacharcolon}{\kern0pt}{\isacharcolon}{\kern0pt}\ {\isasymAA}\ st{\isachardot}{\kern0pt}\ {\isacharquery}{\kern0pt}S{\isadigit{2}}\ {\isasymtau}\ {\isasymsubseteq}\ {\isacharquery}{\kern0pt}S{\isadigit{1}}\ {\isasymtau}{\isachardoublequoteclose}%
\endisatagproof
\isanewline}%
\SNIP{lemma:OclAllInstances-genericBrakeSystem-exec-8}{%
\isatagproof
\ \ \ \ \isakeywordONE{by}\isamarkupfalse%
\ safe%
\endisatagproof
\isanewline}%
\SNIP{lemma:OclAllInstances-genericBrakeSystem-exec-9}{%
\isatagproof
\ \ \isakeywordONE{have}\isamarkupfalse%
\ {\isachardoublequoteopen}{\isasymAnd}\ {\isasymtau}\ {\isacharcolon}{\kern0pt}{\isacharcolon}{\kern0pt}\ {\isasymAA}\ st{\isachardot}{\kern0pt}\ {\isacharquery}{\kern0pt}S{\isadigit{1}}\ {\isasymtau}\ {\isasymsubseteq}\ {\isacharquery}{\kern0pt}S{\isadigit{2}}\ {\isasymtau}{\isachardoublequoteclose}%
\endisatagproof
\isanewline}%
\SNIP{lemma:OclAllInstances-genericBrakeSystem-exec-10}{%
\isatagproof
\ \ \ \ \isakeywordONE{by}\isamarkupfalse%
\ force%
\endisatagproof
\isanewline}%
\SNIP{lemma:OclAllInstances-genericBrakeSystem-exec-11}{%
\isatagproof
\ \ \isakeywordTHREE{thus}\isamarkupfalse%
\ {\isacharquery}{\kern0pt}thesis%
\endisatagproof
\isanewline}%
\SNIP{lemma:OclAllInstances-genericBrakeSystem-exec-12}{%
\isatagproof
\ \ \ \ \isakeywordONE{by}\isamarkupfalse%
{\isacharparenleft}{\kern0pt}insert\ equalityI\ {\isacharbrackleft}{\kern0pt}OF\ B{\isacharbrackright}{\kern0pt}{\isacharcomma}{\kern0pt}\ simp{\isacharparenright}{\kern0pt}%
\endisatagproof
\isanewline}%
\SNIP{lemma:OclAllInstances-genericBrakeSystem-exec-13}{%
\isatagproof
\isakeywordONE{qed}\isamarkupfalse%
\endisatagproof
\isadelimproof
\endisadelimproof
}%
\SNIP{lemma:OclAllInstances-genericBrakeComponent-exec-0}{%
\setisabellecontext{Brake{\isacharunderscore}{\kern0pt}System}%
\isakeywordONE{lemma}\isamarkupfalse%
\ OclAllInstances{\isacharunderscore}{\kern0pt}generic\isactrlsub B\isactrlsub r\isactrlsub a\isactrlsub k\isactrlsub e\isactrlsub C\isactrlsub o\isactrlsub m\isactrlsub p\isactrlsub o\isactrlsub n\isactrlsub e\isactrlsub n\isactrlsub t{\isacharunderscore}{\kern0pt}exec{\isacharcolon}{\kern0pt}\isanewline}%
\SNIP{lemma:OclAllInstances-genericBrakeComponent-exec-1}{%
\ \ \isakeywordTWO{fixes}\ pre{\isacharunderscore}{\kern0pt}post\ {\isacharcolon}{\kern0pt}{\isacharcolon}{\kern0pt}\ {\isachardoublequoteopen}{\isacharparenleft}{\kern0pt}{\isasymAA}{\isacharcomma}{\kern0pt}\ {\isasymAA}\ state{\isacharparenright}{\kern0pt}\ val{\isachardoublequoteclose}\isanewline}%
\SNIP{lemma:OclAllInstances-genericBrakeComponent-exec-2}{%
\ \ \isakeywordTWO{shows}\ {\isachardoublequoteopen}OclAllInstances{\isacharunderscore}{\kern0pt}generic\ pre{\isacharunderscore}{\kern0pt}post\ BrakeComponent\ {\isacharequal}{\kern0pt}\isanewline}%
\SNIP{lemma:OclAllInstances-genericBrakeComponent-exec-3}{%
\ \ \ \ \ \ \ \ \ \ {\isacharparenleft}{\kern0pt}{\isasymlambda}\ {\isasymtau}\ {\isacharcolon}{\kern0pt}{\isacharcolon}{\kern0pt}\ {\isasymAA}\ st{\isachardot}{\kern0pt}\isanewline}%
\SNIP{lemma:OclAllInstances-genericBrakeComponent-exec-4}{%
\ \ \ \ \ \ \ \ \ \ \ \ Abs{\isacharunderscore}{\kern0pt}Set\isactrlsub b\isactrlsub a\isactrlsub s\isactrlsub e\ {\isasymlfloor}{\isasymlfloor}Some\ {\isacharbackquote}{\kern0pt}\ BrakeComponent\ {\isacharbackquote}{\kern0pt}\ ran\ {\isacharparenleft}{\kern0pt}heap\ {\isacharparenleft}{\kern0pt}pre{\isacharunderscore}{\kern0pt}post\ {\isasymtau}{\isacharparenright}{\kern0pt}{\isacharparenright}{\kern0pt}{\isasymrfloor}{\isasymrfloor}{\isacharparenright}{\kern0pt}{\isachardoublequoteclose}\isanewline}%
\SNIP{lemma:OclAllInstances-genericBrakeComponent-exec-5}{%
\isadelimproof
\endisadelimproof
\isatagproof
\isakeywordONE{proof}\isamarkupfalse%
\ {\isacharminus}{\kern0pt}%
\endisatagproof
\isanewline}%
\SNIP{lemma:OclAllInstances-genericBrakeComponent-exec-6}{%
\isatagproof
\ \ \isakeywordONE{let}\isamarkupfalse%
\ {\isacharquery}{\kern0pt}S{\isadigit{1}}\ {\isacharequal}{\kern0pt}\ {\isachardoublequoteopen}{\isasymlambda}\ {\isasymtau}\ {\isacharcolon}{\kern0pt}{\isacharcolon}{\kern0pt}\ {\isasymAA}\ st{\isachardot}{\kern0pt}\ BrakeComponent\ {\isacharbackquote}{\kern0pt}\ ran\ {\isacharparenleft}{\kern0pt}heap\ {\isacharparenleft}{\kern0pt}pre{\isacharunderscore}{\kern0pt}post\ {\isasymtau}{\isacharparenright}{\kern0pt}{\isacharparenright}{\kern0pt}{\isachardoublequoteclose}%
\endisatagproof
\isanewline}%
\SNIP{lemma:OclAllInstances-genericBrakeComponent-exec-7}{%
\isatagproof
\ \ \isakeywordONE{let}\isamarkupfalse%
\ {\isacharquery}{\kern0pt}S{\isadigit{2}}\ {\isacharequal}{\kern0pt}\ {\isachardoublequoteopen}{\isasymlambda}\ {\isasymtau}\ {\isacharcolon}{\kern0pt}{\isacharcolon}{\kern0pt}\ {\isasymAA}\ st{\isachardot}{\kern0pt}\ {\isacharquery}{\kern0pt}S{\isadigit{1}}\ {\isasymtau}\ {\isacharminus}{\kern0pt}\ {\isacharbraceleft}{\kern0pt}None{\isacharbraceright}{\kern0pt}{\isachardoublequoteclose}%
\endisatagproof
\isanewline}%
\SNIP{lemma:OclAllInstances-genericBrakeComponent-exec-8}{%
\isatagproof
\ \ \isakeywordONE{have}\isamarkupfalse%
\ B{\isacharcolon}{\kern0pt}\ {\isachardoublequoteopen}{\isasymAnd}\ {\isasymtau}\ {\isacharcolon}{\kern0pt}{\isacharcolon}{\kern0pt}\ {\isasymAA}\ st{\isachardot}{\kern0pt}\ {\isacharquery}{\kern0pt}S{\isadigit{2}}\ {\isasymtau}\ {\isasymsubseteq}\ {\isacharquery}{\kern0pt}S{\isadigit{1}}\ {\isasymtau}{\isachardoublequoteclose}%
\endisatagproof
\isanewline}%
\SNIP{lemma:OclAllInstances-genericBrakeComponent-exec-9}{%
\isatagproof
\ \ \ \ \isakeywordONE{by}\isamarkupfalse%
\ safe%
\endisatagproof
\isanewline}%
\SNIP{lemma:OclAllInstances-genericBrakeComponent-exec-10}{%
\isatagproof
\ \ \isakeywordONE{have}\isamarkupfalse%
\ {\isachardoublequoteopen}{\isasymAnd}\ {\isasymtau}\ {\isacharcolon}{\kern0pt}{\isacharcolon}{\kern0pt}\ {\isasymAA}\ st{\isachardot}{\kern0pt}\ {\isacharquery}{\kern0pt}S{\isadigit{1}}\ {\isasymtau}\ {\isasymsubseteq}\ {\isacharquery}{\kern0pt}S{\isadigit{2}}\ {\isasymtau}{\isachardoublequoteclose}%
\endisatagproof
\isanewline}%
\SNIP{lemma:OclAllInstances-genericBrakeComponent-exec-11}{%
\isatagproof
\ \ \ \ \isakeywordONE{by}\isamarkupfalse%
\ force%
\endisatagproof
\isanewline}%
\SNIP{lemma:OclAllInstances-genericBrakeComponent-exec-12}{%
\isatagproof
\ \ \isakeywordTHREE{thus}\isamarkupfalse%
\ {\isacharquery}{\kern0pt}thesis%
\endisatagproof
\isanewline}%
\SNIP{lemma:OclAllInstances-genericBrakeComponent-exec-13}{%
\isatagproof
\ \ \ \ \isakeywordONE{by}\isamarkupfalse%
{\isacharparenleft}{\kern0pt}insert\ equalityI\ {\isacharbrackleft}{\kern0pt}OF\ B{\isacharbrackright}{\kern0pt}{\isacharcomma}{\kern0pt}\ simp{\isacharparenright}{\kern0pt}%
\endisatagproof
\isanewline}%
\SNIP{lemma:OclAllInstances-genericBrakeComponent-exec-14}{%
\isatagproof
\isakeywordONE{qed}\isamarkupfalse%
\endisatagproof
\isadelimproof
\endisadelimproof
}%
\SNIP{lemma:OclAllInstances-genericABSSensor-exec-0}{%
\setisabellecontext{Brake{\isacharunderscore}{\kern0pt}System}%
\isakeywordONE{lemma}\isamarkupfalse%
\ OclAllInstances{\isacharunderscore}{\kern0pt}generic\isactrlsub A\isactrlsub B\isactrlsub S\isactrlsub S\isactrlsub e\isactrlsub n\isactrlsub s\isactrlsub o\isactrlsub r{\isacharunderscore}{\kern0pt}exec{\isacharcolon}{\kern0pt}\isanewline}%
\SNIP{lemma:OclAllInstances-genericABSSensor-exec-1}{%
\ \ \isakeywordTWO{fixes}\ pre{\isacharunderscore}{\kern0pt}post\ {\isacharcolon}{\kern0pt}{\isacharcolon}{\kern0pt}\ {\isachardoublequoteopen}{\isacharparenleft}{\kern0pt}{\isasymAA}{\isacharcomma}{\kern0pt}\ {\isasymAA}\ state{\isacharparenright}{\kern0pt}\ val{\isachardoublequoteclose}\isanewline}%
\SNIP{lemma:OclAllInstances-genericABSSensor-exec-2}{%
\ \ \isakeywordTWO{shows}\ {\isachardoublequoteopen}OclAllInstances{\isacharunderscore}{\kern0pt}generic\ pre{\isacharunderscore}{\kern0pt}post\ ABSSensor\ {\isacharequal}{\kern0pt}\isanewline}%
\SNIP{lemma:OclAllInstances-genericABSSensor-exec-3}{%
\ \ \ \ \ \ \ \ \ \ {\isacharparenleft}{\kern0pt}{\isasymlambda}\ {\isasymtau}\ {\isacharcolon}{\kern0pt}{\isacharcolon}{\kern0pt}\ {\isasymAA}\ st{\isachardot}{\kern0pt}\ Abs{\isacharunderscore}{\kern0pt}Set\isactrlsub b\isactrlsub a\isactrlsub s\isactrlsub e\ {\isasymlfloor}{\isasymlfloor}Some\ {\isacharbackquote}{\kern0pt}\ ABSSensor\ {\isacharbackquote}{\kern0pt}\ ran\ {\isacharparenleft}{\kern0pt}heap\ {\isacharparenleft}{\kern0pt}pre{\isacharunderscore}{\kern0pt}post\ {\isasymtau}{\isacharparenright}{\kern0pt}{\isacharparenright}{\kern0pt}{\isasymrfloor}{\isasymrfloor}{\isacharparenright}{\kern0pt}{\isachardoublequoteclose}\isanewline}%
\SNIP{lemma:OclAllInstances-genericABSSensor-exec-4}{%
\isadelimproof
\endisadelimproof
\isatagproof
\isakeywordONE{proof}\isamarkupfalse%
\ {\isacharminus}{\kern0pt}%
\endisatagproof
\isanewline}%
\SNIP{lemma:OclAllInstances-genericABSSensor-exec-5}{%
\isatagproof
\ \ \isakeywordONE{let}\isamarkupfalse%
\ {\isacharquery}{\kern0pt}S{\isadigit{1}}\ {\isacharequal}{\kern0pt}\ {\isachardoublequoteopen}{\isasymlambda}\ {\isasymtau}\ {\isacharcolon}{\kern0pt}{\isacharcolon}{\kern0pt}\ {\isasymAA}\ st{\isachardot}{\kern0pt}\ ABSSensor\ {\isacharbackquote}{\kern0pt}\ ran\ {\isacharparenleft}{\kern0pt}heap\ {\isacharparenleft}{\kern0pt}pre{\isacharunderscore}{\kern0pt}post\ {\isasymtau}{\isacharparenright}{\kern0pt}{\isacharparenright}{\kern0pt}{\isachardoublequoteclose}%
\endisatagproof
\isanewline}%
\SNIP{lemma:OclAllInstances-genericABSSensor-exec-6}{%
\isatagproof
\ \ \isakeywordONE{let}\isamarkupfalse%
\ {\isacharquery}{\kern0pt}S{\isadigit{2}}\ {\isacharequal}{\kern0pt}\ {\isachardoublequoteopen}{\isasymlambda}\ {\isasymtau}\ {\isacharcolon}{\kern0pt}{\isacharcolon}{\kern0pt}\ {\isasymAA}\ st{\isachardot}{\kern0pt}\ {\isacharquery}{\kern0pt}S{\isadigit{1}}\ {\isasymtau}\ {\isacharminus}{\kern0pt}\ {\isacharbraceleft}{\kern0pt}None{\isacharbraceright}{\kern0pt}{\isachardoublequoteclose}%
\endisatagproof
\isanewline}%
\SNIP{lemma:OclAllInstances-genericABSSensor-exec-7}{%
\isatagproof
\ \ \isakeywordONE{have}\isamarkupfalse%
\ B{\isacharcolon}{\kern0pt}\ {\isachardoublequoteopen}{\isasymAnd}\ {\isasymtau}\ {\isacharcolon}{\kern0pt}{\isacharcolon}{\kern0pt}\ {\isasymAA}\ st{\isachardot}{\kern0pt}\ {\isacharquery}{\kern0pt}S{\isadigit{2}}\ {\isasymtau}\ {\isasymsubseteq}\ {\isacharquery}{\kern0pt}S{\isadigit{1}}\ {\isasymtau}{\isachardoublequoteclose}%
\endisatagproof
\isanewline}%
\SNIP{lemma:OclAllInstances-genericABSSensor-exec-8}{%
\isatagproof
\ \ \ \ \isakeywordONE{by}\isamarkupfalse%
\ safe%
\endisatagproof
\isanewline}%
\SNIP{lemma:OclAllInstances-genericABSSensor-exec-9}{%
\isatagproof
\ \ \isakeywordONE{have}\isamarkupfalse%
\ {\isachardoublequoteopen}{\isasymAnd}\ {\isasymtau}\ {\isacharcolon}{\kern0pt}{\isacharcolon}{\kern0pt}\ {\isasymAA}\ st{\isachardot}{\kern0pt}\ {\isacharquery}{\kern0pt}S{\isadigit{1}}\ {\isasymtau}\ {\isasymsubseteq}\ {\isacharquery}{\kern0pt}S{\isadigit{2}}\ {\isasymtau}{\isachardoublequoteclose}%
\endisatagproof
\isanewline}%
\SNIP{lemma:OclAllInstances-genericABSSensor-exec-10}{%
\isatagproof
\ \ \ \ \isakeywordONE{by}\isamarkupfalse%
\ force%
\endisatagproof
\isanewline}%
\SNIP{lemma:OclAllInstances-genericABSSensor-exec-11}{%
\isatagproof
\ \ \isakeywordTHREE{thus}\isamarkupfalse%
\ {\isacharquery}{\kern0pt}thesis%
\endisatagproof
\isanewline}%
\SNIP{lemma:OclAllInstances-genericABSSensor-exec-12}{%
\isatagproof
\ \ \ \ \isakeywordONE{by}\isamarkupfalse%
{\isacharparenleft}{\kern0pt}insert\ equalityI\ {\isacharbrackleft}{\kern0pt}OF\ B{\isacharbrackright}{\kern0pt}{\isacharcomma}{\kern0pt}\ simp{\isacharparenright}{\kern0pt}%
\endisatagproof
\isanewline}%
\SNIP{lemma:OclAllInstances-genericABSSensor-exec-13}{%
\isatagproof
\isakeywordONE{qed}\isamarkupfalse%
\endisatagproof
\isadelimproof
\endisadelimproof
}%
\SNIP{lemma:OclAllInstances-genericBrakeCaliper-exec-0}{%
\setisabellecontext{Brake{\isacharunderscore}{\kern0pt}System}%
\isakeywordONE{lemma}\isamarkupfalse%
\ OclAllInstances{\isacharunderscore}{\kern0pt}generic\isactrlsub B\isactrlsub r\isactrlsub a\isactrlsub k\isactrlsub e\isactrlsub C\isactrlsub a\isactrlsub l\isactrlsub i\isactrlsub p\isactrlsub e\isactrlsub r{\isacharunderscore}{\kern0pt}exec{\isacharcolon}{\kern0pt}\isanewline}%
\SNIP{lemma:OclAllInstances-genericBrakeCaliper-exec-1}{%
\ \ \isakeywordTWO{fixes}\ pre{\isacharunderscore}{\kern0pt}post\ {\isacharcolon}{\kern0pt}{\isacharcolon}{\kern0pt}\ {\isachardoublequoteopen}{\isacharparenleft}{\kern0pt}{\isasymAA}{\isacharcomma}{\kern0pt}\ {\isasymAA}\ state{\isacharparenright}{\kern0pt}\ val{\isachardoublequoteclose}\isanewline}%
\SNIP{lemma:OclAllInstances-genericBrakeCaliper-exec-2}{%
\ \ \isakeywordTWO{shows}\ {\isachardoublequoteopen}OclAllInstances{\isacharunderscore}{\kern0pt}generic\ pre{\isacharunderscore}{\kern0pt}post\ BrakeCaliper\ {\isacharequal}{\kern0pt}\isanewline}%
\SNIP{lemma:OclAllInstances-genericBrakeCaliper-exec-3}{%
\ \ \ \ \ \ \ \ \ \ {\isacharparenleft}{\kern0pt}{\isasymlambda}\ {\isasymtau}\ {\isacharcolon}{\kern0pt}{\isacharcolon}{\kern0pt}\ {\isasymAA}\ st{\isachardot}{\kern0pt}\ Abs{\isacharunderscore}{\kern0pt}Set\isactrlsub b\isactrlsub a\isactrlsub s\isactrlsub e\ {\isasymlfloor}{\isasymlfloor}Some\ {\isacharbackquote}{\kern0pt}\ BrakeCaliper\ {\isacharbackquote}{\kern0pt}\ ran\ {\isacharparenleft}{\kern0pt}heap\ {\isacharparenleft}{\kern0pt}pre{\isacharunderscore}{\kern0pt}post\ {\isasymtau}{\isacharparenright}{\kern0pt}{\isacharparenright}{\kern0pt}{\isasymrfloor}{\isasymrfloor}{\isacharparenright}{\kern0pt}{\isachardoublequoteclose}\isanewline}%
\SNIP{lemma:OclAllInstances-genericBrakeCaliper-exec-4}{%
\isadelimproof
\endisadelimproof
\isatagproof
\isakeywordONE{proof}\isamarkupfalse%
\ {\isacharminus}{\kern0pt}%
\endisatagproof
\isanewline}%
\SNIP{lemma:OclAllInstances-genericBrakeCaliper-exec-5}{%
\isatagproof
\ \ \isakeywordONE{let}\isamarkupfalse%
\ {\isacharquery}{\kern0pt}S{\isadigit{1}}\ {\isacharequal}{\kern0pt}\ {\isachardoublequoteopen}{\isasymlambda}\ {\isasymtau}\ {\isacharcolon}{\kern0pt}{\isacharcolon}{\kern0pt}\ {\isasymAA}\ st{\isachardot}{\kern0pt}\ BrakeCaliper\ {\isacharbackquote}{\kern0pt}\ ran\ {\isacharparenleft}{\kern0pt}heap\ {\isacharparenleft}{\kern0pt}pre{\isacharunderscore}{\kern0pt}post\ {\isasymtau}{\isacharparenright}{\kern0pt}{\isacharparenright}{\kern0pt}{\isachardoublequoteclose}%
\endisatagproof
\isanewline}%
\SNIP{lemma:OclAllInstances-genericBrakeCaliper-exec-6}{%
\isatagproof
\ \ \isakeywordONE{let}\isamarkupfalse%
\ {\isacharquery}{\kern0pt}S{\isadigit{2}}\ {\isacharequal}{\kern0pt}\ {\isachardoublequoteopen}{\isasymlambda}\ {\isasymtau}\ {\isacharcolon}{\kern0pt}{\isacharcolon}{\kern0pt}\ {\isasymAA}\ st{\isachardot}{\kern0pt}\ {\isacharquery}{\kern0pt}S{\isadigit{1}}\ {\isasymtau}\ {\isacharminus}{\kern0pt}\ {\isacharbraceleft}{\kern0pt}None{\isacharbraceright}{\kern0pt}{\isachardoublequoteclose}%
\endisatagproof
\isanewline}%
\SNIP{lemma:OclAllInstances-genericBrakeCaliper-exec-7}{%
\isatagproof
\ \ \isakeywordONE{have}\isamarkupfalse%
\ B{\isacharcolon}{\kern0pt}\ {\isachardoublequoteopen}{\isasymAnd}\ {\isasymtau}\ {\isacharcolon}{\kern0pt}{\isacharcolon}{\kern0pt}\ {\isasymAA}\ st{\isachardot}{\kern0pt}\ {\isacharquery}{\kern0pt}S{\isadigit{2}}\ {\isasymtau}\ {\isasymsubseteq}\ {\isacharquery}{\kern0pt}S{\isadigit{1}}\ {\isasymtau}{\isachardoublequoteclose}%
\endisatagproof
\isanewline}%
\SNIP{lemma:OclAllInstances-genericBrakeCaliper-exec-8}{%
\isatagproof
\ \ \ \ \isakeywordONE{by}\isamarkupfalse%
\ safe%
\endisatagproof
\isanewline}%
\SNIP{lemma:OclAllInstances-genericBrakeCaliper-exec-9}{%
\isatagproof
\ \ \isakeywordONE{have}\isamarkupfalse%
\ {\isachardoublequoteopen}{\isasymAnd}\ {\isasymtau}\ {\isacharcolon}{\kern0pt}{\isacharcolon}{\kern0pt}\ {\isasymAA}\ st{\isachardot}{\kern0pt}\ {\isacharquery}{\kern0pt}S{\isadigit{1}}\ {\isasymtau}\ {\isasymsubseteq}\ {\isacharquery}{\kern0pt}S{\isadigit{2}}\ {\isasymtau}{\isachardoublequoteclose}%
\endisatagproof
\isanewline}%
\SNIP{lemma:OclAllInstances-genericBrakeCaliper-exec-10}{%
\isatagproof
\ \ \ \ \isakeywordONE{by}\isamarkupfalse%
\ force%
\endisatagproof
\isanewline}%
\SNIP{lemma:OclAllInstances-genericBrakeCaliper-exec-11}{%
\isatagproof
\ \ \isakeywordTHREE{thus}\isamarkupfalse%
\ {\isacharquery}{\kern0pt}thesis%
\endisatagproof
\isanewline}%
\SNIP{lemma:OclAllInstances-genericBrakeCaliper-exec-12}{%
\isatagproof
\ \ \ \ \isakeywordONE{by}\isamarkupfalse%
{\isacharparenleft}{\kern0pt}insert\ equalityI\ {\isacharbrackleft}{\kern0pt}OF\ B{\isacharbrackright}{\kern0pt}{\isacharcomma}{\kern0pt}\ simp{\isacharparenright}{\kern0pt}%
\endisatagproof
\isanewline}%
\SNIP{lemma:OclAllInstances-genericBrakeCaliper-exec-13}{%
\isatagproof
\isakeywordONE{qed}\isamarkupfalse%
\endisatagproof
\isadelimproof
\endisadelimproof
}%
\SNIP{lemma:OclAllInstances-genericBrakeHose-exec-0}{%
\setisabellecontext{Brake{\isacharunderscore}{\kern0pt}System}%
\isakeywordONE{lemma}\isamarkupfalse%
\ OclAllInstances{\isacharunderscore}{\kern0pt}generic\isactrlsub B\isactrlsub r\isactrlsub a\isactrlsub k\isactrlsub e\isactrlsub H\isactrlsub o\isactrlsub s\isactrlsub e{\isacharunderscore}{\kern0pt}exec{\isacharcolon}{\kern0pt}\isanewline}%
\SNIP{lemma:OclAllInstances-genericBrakeHose-exec-1}{%
\ \ \isakeywordTWO{fixes}\ pre{\isacharunderscore}{\kern0pt}post\ {\isacharcolon}{\kern0pt}{\isacharcolon}{\kern0pt}\ {\isachardoublequoteopen}{\isacharparenleft}{\kern0pt}{\isasymAA}{\isacharcomma}{\kern0pt}\ {\isasymAA}\ state{\isacharparenright}{\kern0pt}\ val{\isachardoublequoteclose}\isanewline}%
\SNIP{lemma:OclAllInstances-genericBrakeHose-exec-2}{%
\ \ \isakeywordTWO{shows}\ {\isachardoublequoteopen}OclAllInstances{\isacharunderscore}{\kern0pt}generic\ pre{\isacharunderscore}{\kern0pt}post\ BrakeHose\ {\isacharequal}{\kern0pt}\isanewline}%
\SNIP{lemma:OclAllInstances-genericBrakeHose-exec-3}{%
\ \ \ \ \ \ \ \ \ \ {\isacharparenleft}{\kern0pt}{\isasymlambda}\ {\isasymtau}\ {\isacharcolon}{\kern0pt}{\isacharcolon}{\kern0pt}\ {\isasymAA}\ st{\isachardot}{\kern0pt}\ Abs{\isacharunderscore}{\kern0pt}Set\isactrlsub b\isactrlsub a\isactrlsub s\isactrlsub e\ {\isasymlfloor}{\isasymlfloor}Some\ {\isacharbackquote}{\kern0pt}\ BrakeHose\ {\isacharbackquote}{\kern0pt}\ ran\ {\isacharparenleft}{\kern0pt}heap\ {\isacharparenleft}{\kern0pt}pre{\isacharunderscore}{\kern0pt}post\ {\isasymtau}{\isacharparenright}{\kern0pt}{\isacharparenright}{\kern0pt}{\isasymrfloor}{\isasymrfloor}{\isacharparenright}{\kern0pt}{\isachardoublequoteclose}\isanewline}%
\SNIP{lemma:OclAllInstances-genericBrakeHose-exec-4}{%
\isadelimproof
\endisadelimproof
\isatagproof
\isakeywordONE{proof}\isamarkupfalse%
\ {\isacharminus}{\kern0pt}%
\endisatagproof
\isanewline}%
\SNIP{lemma:OclAllInstances-genericBrakeHose-exec-5}{%
\isatagproof
\ \ \isakeywordONE{let}\isamarkupfalse%
\ {\isacharquery}{\kern0pt}S{\isadigit{1}}\ {\isacharequal}{\kern0pt}\ {\isachardoublequoteopen}{\isasymlambda}\ {\isasymtau}\ {\isacharcolon}{\kern0pt}{\isacharcolon}{\kern0pt}\ {\isasymAA}\ st{\isachardot}{\kern0pt}\ BrakeHose\ {\isacharbackquote}{\kern0pt}\ ran\ {\isacharparenleft}{\kern0pt}heap\ {\isacharparenleft}{\kern0pt}pre{\isacharunderscore}{\kern0pt}post\ {\isasymtau}{\isacharparenright}{\kern0pt}{\isacharparenright}{\kern0pt}{\isachardoublequoteclose}%
\endisatagproof
\isanewline}%
\SNIP{lemma:OclAllInstances-genericBrakeHose-exec-6}{%
\isatagproof
\ \ \isakeywordONE{let}\isamarkupfalse%
\ {\isacharquery}{\kern0pt}S{\isadigit{2}}\ {\isacharequal}{\kern0pt}\ {\isachardoublequoteopen}{\isasymlambda}\ {\isasymtau}\ {\isacharcolon}{\kern0pt}{\isacharcolon}{\kern0pt}\ {\isasymAA}\ st{\isachardot}{\kern0pt}\ {\isacharquery}{\kern0pt}S{\isadigit{1}}\ {\isasymtau}\ {\isacharminus}{\kern0pt}\ {\isacharbraceleft}{\kern0pt}None{\isacharbraceright}{\kern0pt}{\isachardoublequoteclose}%
\endisatagproof
\isanewline}%
\SNIP{lemma:OclAllInstances-genericBrakeHose-exec-7}{%
\isatagproof
\ \ \isakeywordONE{have}\isamarkupfalse%
\ B{\isacharcolon}{\kern0pt}\ {\isachardoublequoteopen}{\isasymAnd}\ {\isasymtau}\ {\isacharcolon}{\kern0pt}{\isacharcolon}{\kern0pt}\ {\isasymAA}\ st{\isachardot}{\kern0pt}\ {\isacharquery}{\kern0pt}S{\isadigit{2}}\ {\isasymtau}\ {\isasymsubseteq}\ {\isacharquery}{\kern0pt}S{\isadigit{1}}\ {\isasymtau}{\isachardoublequoteclose}%
\endisatagproof
\isanewline}%
\SNIP{lemma:OclAllInstances-genericBrakeHose-exec-8}{%
\isatagproof
\ \ \ \ \isakeywordONE{by}\isamarkupfalse%
\ safe%
\endisatagproof
\isanewline}%
\SNIP{lemma:OclAllInstances-genericBrakeHose-exec-9}{%
\isatagproof
\ \ \isakeywordONE{have}\isamarkupfalse%
\ {\isachardoublequoteopen}{\isasymAnd}\ {\isasymtau}\ {\isacharcolon}{\kern0pt}{\isacharcolon}{\kern0pt}\ {\isasymAA}\ st{\isachardot}{\kern0pt}\ {\isacharquery}{\kern0pt}S{\isadigit{1}}\ {\isasymtau}\ {\isasymsubseteq}\ {\isacharquery}{\kern0pt}S{\isadigit{2}}\ {\isasymtau}{\isachardoublequoteclose}%
\endisatagproof
\isanewline}%
\SNIP{lemma:OclAllInstances-genericBrakeHose-exec-10}{%
\isatagproof
\ \ \ \ \isakeywordONE{by}\isamarkupfalse%
\ force%
\endisatagproof
\isanewline}%
\SNIP{lemma:OclAllInstances-genericBrakeHose-exec-11}{%
\isatagproof
\ \ \isakeywordTHREE{thus}\isamarkupfalse%
\ {\isacharquery}{\kern0pt}thesis%
\endisatagproof
\isanewline}%
\SNIP{lemma:OclAllInstances-genericBrakeHose-exec-12}{%
\isatagproof
\ \ \ \ \isakeywordONE{by}\isamarkupfalse%
{\isacharparenleft}{\kern0pt}insert\ equalityI\ {\isacharbrackleft}{\kern0pt}OF\ B{\isacharbrackright}{\kern0pt}{\isacharcomma}{\kern0pt}\ simp{\isacharparenright}{\kern0pt}%
\endisatagproof
\isanewline}%
\SNIP{lemma:OclAllInstances-genericBrakeHose-exec-13}{%
\isatagproof
\isakeywordONE{qed}\isamarkupfalse%
\endisatagproof
\isadelimproof
\endisadelimproof
}%
\SNIP{lemma:OclAllInstances-genericBrakeDisk-exec-0}{%
\setisabellecontext{Brake{\isacharunderscore}{\kern0pt}System}%
\isakeywordONE{lemma}\isamarkupfalse%
\ OclAllInstances{\isacharunderscore}{\kern0pt}generic\isactrlsub B\isactrlsub r\isactrlsub a\isactrlsub k\isactrlsub e\isactrlsub D\isactrlsub i\isactrlsub s\isactrlsub k{\isacharunderscore}{\kern0pt}exec{\isacharcolon}{\kern0pt}\isanewline}%
\SNIP{lemma:OclAllInstances-genericBrakeDisk-exec-1}{%
\ \ \isakeywordTWO{fixes}\ pre{\isacharunderscore}{\kern0pt}post\ {\isacharcolon}{\kern0pt}{\isacharcolon}{\kern0pt}\ {\isachardoublequoteopen}{\isacharparenleft}{\kern0pt}{\isasymAA}{\isacharcomma}{\kern0pt}\ {\isasymAA}\ state{\isacharparenright}{\kern0pt}\ val{\isachardoublequoteclose}\isanewline}%
\SNIP{lemma:OclAllInstances-genericBrakeDisk-exec-2}{%
\ \ \isakeywordTWO{shows}\ {\isachardoublequoteopen}OclAllInstances{\isacharunderscore}{\kern0pt}generic\ pre{\isacharunderscore}{\kern0pt}post\ BrakeDisk\ {\isacharequal}{\kern0pt}\isanewline}%
\SNIP{lemma:OclAllInstances-genericBrakeDisk-exec-3}{%
\ \ \ \ \ \ \ \ \ \ {\isacharparenleft}{\kern0pt}{\isasymlambda}\ {\isasymtau}\ {\isacharcolon}{\kern0pt}{\isacharcolon}{\kern0pt}\ {\isasymAA}\ st{\isachardot}{\kern0pt}\ Abs{\isacharunderscore}{\kern0pt}Set\isactrlsub b\isactrlsub a\isactrlsub s\isactrlsub e\ {\isasymlfloor}{\isasymlfloor}Some\ {\isacharbackquote}{\kern0pt}\ BrakeDisk\ {\isacharbackquote}{\kern0pt}\ ran\ {\isacharparenleft}{\kern0pt}heap\ {\isacharparenleft}{\kern0pt}pre{\isacharunderscore}{\kern0pt}post\ {\isasymtau}{\isacharparenright}{\kern0pt}{\isacharparenright}{\kern0pt}{\isasymrfloor}{\isasymrfloor}{\isacharparenright}{\kern0pt}{\isachardoublequoteclose}\isanewline}%
\SNIP{lemma:OclAllInstances-genericBrakeDisk-exec-4}{%
\isadelimproof
\endisadelimproof
\isatagproof
\isakeywordONE{proof}\isamarkupfalse%
\ {\isacharminus}{\kern0pt}%
\endisatagproof
\isanewline}%
\SNIP{lemma:OclAllInstances-genericBrakeDisk-exec-5}{%
\isatagproof
\ \ \isakeywordONE{let}\isamarkupfalse%
\ {\isacharquery}{\kern0pt}S{\isadigit{1}}\ {\isacharequal}{\kern0pt}\ {\isachardoublequoteopen}{\isasymlambda}\ {\isasymtau}\ {\isacharcolon}{\kern0pt}{\isacharcolon}{\kern0pt}\ {\isasymAA}\ st{\isachardot}{\kern0pt}\ BrakeDisk\ {\isacharbackquote}{\kern0pt}\ ran\ {\isacharparenleft}{\kern0pt}heap\ {\isacharparenleft}{\kern0pt}pre{\isacharunderscore}{\kern0pt}post\ {\isasymtau}{\isacharparenright}{\kern0pt}{\isacharparenright}{\kern0pt}{\isachardoublequoteclose}%
\endisatagproof
\isanewline}%
\SNIP{lemma:OclAllInstances-genericBrakeDisk-exec-6}{%
\isatagproof
\ \ \isakeywordONE{let}\isamarkupfalse%
\ {\isacharquery}{\kern0pt}S{\isadigit{2}}\ {\isacharequal}{\kern0pt}\ {\isachardoublequoteopen}{\isasymlambda}\ {\isasymtau}\ {\isacharcolon}{\kern0pt}{\isacharcolon}{\kern0pt}\ {\isasymAA}\ st{\isachardot}{\kern0pt}\ {\isacharquery}{\kern0pt}S{\isadigit{1}}\ {\isasymtau}\ {\isacharminus}{\kern0pt}\ {\isacharbraceleft}{\kern0pt}None{\isacharbraceright}{\kern0pt}{\isachardoublequoteclose}%
\endisatagproof
\isanewline}%
\SNIP{lemma:OclAllInstances-genericBrakeDisk-exec-7}{%
\isatagproof
\ \ \isakeywordONE{have}\isamarkupfalse%
\ B{\isacharcolon}{\kern0pt}\ {\isachardoublequoteopen}{\isasymAnd}\ {\isasymtau}\ {\isacharcolon}{\kern0pt}{\isacharcolon}{\kern0pt}\ {\isasymAA}\ st{\isachardot}{\kern0pt}\ {\isacharquery}{\kern0pt}S{\isadigit{2}}\ {\isasymtau}\ {\isasymsubseteq}\ {\isacharquery}{\kern0pt}S{\isadigit{1}}\ {\isasymtau}{\isachardoublequoteclose}%
\endisatagproof
\isanewline}%
\SNIP{lemma:OclAllInstances-genericBrakeDisk-exec-8}{%
\isatagproof
\ \ \ \ \isakeywordONE{by}\isamarkupfalse%
\ safe%
\endisatagproof
\isanewline}%
\SNIP{lemma:OclAllInstances-genericBrakeDisk-exec-9}{%
\isatagproof
\ \ \isakeywordONE{have}\isamarkupfalse%
\ {\isachardoublequoteopen}{\isasymAnd}\ {\isasymtau}\ {\isacharcolon}{\kern0pt}{\isacharcolon}{\kern0pt}\ {\isasymAA}\ st{\isachardot}{\kern0pt}\ {\isacharquery}{\kern0pt}S{\isadigit{1}}\ {\isasymtau}\ {\isasymsubseteq}\ {\isacharquery}{\kern0pt}S{\isadigit{2}}\ {\isasymtau}{\isachardoublequoteclose}%
\endisatagproof
\isanewline}%
\SNIP{lemma:OclAllInstances-genericBrakeDisk-exec-10}{%
\isatagproof
\ \ \ \ \isakeywordONE{by}\isamarkupfalse%
\ force%
\endisatagproof
\isanewline}%
\SNIP{lemma:OclAllInstances-genericBrakeDisk-exec-11}{%
\isatagproof
\ \ \isakeywordTHREE{thus}\isamarkupfalse%
\ {\isacharquery}{\kern0pt}thesis%
\endisatagproof
\isanewline}%
\SNIP{lemma:OclAllInstances-genericBrakeDisk-exec-12}{%
\isatagproof
\ \ \ \ \isakeywordONE{by}\isamarkupfalse%
{\isacharparenleft}{\kern0pt}insert\ equalityI\ {\isacharbrackleft}{\kern0pt}OF\ B{\isacharbrackright}{\kern0pt}{\isacharcomma}{\kern0pt}\ simp{\isacharparenright}{\kern0pt}%
\endisatagproof
\isanewline}%
\SNIP{lemma:OclAllInstances-genericBrakeDisk-exec-13}{%
\isatagproof
\isakeywordONE{qed}\isamarkupfalse%
\endisatagproof
\isadelimproof
\endisadelimproof
}%
\SNIP{lemma:OclAllInstances-genericBrakePad-exec-0}{%
\setisabellecontext{Brake{\isacharunderscore}{\kern0pt}System}%
\isakeywordONE{lemma}\isamarkupfalse%
\ OclAllInstances{\isacharunderscore}{\kern0pt}generic\isactrlsub B\isactrlsub r\isactrlsub a\isactrlsub k\isactrlsub e\isactrlsub P\isactrlsub a\isactrlsub d{\isacharunderscore}{\kern0pt}exec{\isacharcolon}{\kern0pt}\isanewline}%
\SNIP{lemma:OclAllInstances-genericBrakePad-exec-1}{%
\ \ \isakeywordTWO{fixes}\ pre{\isacharunderscore}{\kern0pt}post\ {\isacharcolon}{\kern0pt}{\isacharcolon}{\kern0pt}\ {\isachardoublequoteopen}{\isacharparenleft}{\kern0pt}{\isasymAA}{\isacharcomma}{\kern0pt}\ {\isasymAA}\ state{\isacharparenright}{\kern0pt}\ val{\isachardoublequoteclose}\isanewline}%
\SNIP{lemma:OclAllInstances-genericBrakePad-exec-2}{%
\ \ \isakeywordTWO{shows}\ {\isachardoublequoteopen}OclAllInstances{\isacharunderscore}{\kern0pt}generic\ pre{\isacharunderscore}{\kern0pt}post\ BrakePad\ {\isacharequal}{\kern0pt}\isanewline}%
\SNIP{lemma:OclAllInstances-genericBrakePad-exec-3}{%
\ \ \ \ \ \ \ \ \ \ {\isacharparenleft}{\kern0pt}{\isasymlambda}\ {\isasymtau}\ {\isacharcolon}{\kern0pt}{\isacharcolon}{\kern0pt}\ {\isasymAA}\ st{\isachardot}{\kern0pt}\ Abs{\isacharunderscore}{\kern0pt}Set\isactrlsub b\isactrlsub a\isactrlsub s\isactrlsub e\ {\isasymlfloor}{\isasymlfloor}Some\ {\isacharbackquote}{\kern0pt}\ BrakePad\ {\isacharbackquote}{\kern0pt}\ ran\ {\isacharparenleft}{\kern0pt}heap\ {\isacharparenleft}{\kern0pt}pre{\isacharunderscore}{\kern0pt}post\ {\isasymtau}{\isacharparenright}{\kern0pt}{\isacharparenright}{\kern0pt}{\isasymrfloor}{\isasymrfloor}{\isacharparenright}{\kern0pt}{\isachardoublequoteclose}\isanewline}%
\SNIP{lemma:OclAllInstances-genericBrakePad-exec-4}{%
\isadelimproof
\endisadelimproof
\isatagproof
\isakeywordONE{proof}\isamarkupfalse%
\ {\isacharminus}{\kern0pt}%
\endisatagproof
\isanewline}%
\SNIP{lemma:OclAllInstances-genericBrakePad-exec-5}{%
\isatagproof
\ \ \isakeywordONE{let}\isamarkupfalse%
\ {\isacharquery}{\kern0pt}S{\isadigit{1}}\ {\isacharequal}{\kern0pt}\ {\isachardoublequoteopen}{\isasymlambda}\ {\isasymtau}\ {\isacharcolon}{\kern0pt}{\isacharcolon}{\kern0pt}\ {\isasymAA}\ st{\isachardot}{\kern0pt}\ BrakePad\ {\isacharbackquote}{\kern0pt}\ ran\ {\isacharparenleft}{\kern0pt}heap\ {\isacharparenleft}{\kern0pt}pre{\isacharunderscore}{\kern0pt}post\ {\isasymtau}{\isacharparenright}{\kern0pt}{\isacharparenright}{\kern0pt}{\isachardoublequoteclose}%
\endisatagproof
\isanewline}%
\SNIP{lemma:OclAllInstances-genericBrakePad-exec-6}{%
\isatagproof
\ \ \isakeywordONE{let}\isamarkupfalse%
\ {\isacharquery}{\kern0pt}S{\isadigit{2}}\ {\isacharequal}{\kern0pt}\ {\isachardoublequoteopen}{\isasymlambda}\ {\isasymtau}\ {\isacharcolon}{\kern0pt}{\isacharcolon}{\kern0pt}\ {\isasymAA}\ st{\isachardot}{\kern0pt}\ {\isacharquery}{\kern0pt}S{\isadigit{1}}\ {\isasymtau}\ {\isacharminus}{\kern0pt}\ {\isacharbraceleft}{\kern0pt}None{\isacharbraceright}{\kern0pt}{\isachardoublequoteclose}%
\endisatagproof
\isanewline}%
\SNIP{lemma:OclAllInstances-genericBrakePad-exec-7}{%
\isatagproof
\ \ \isakeywordONE{have}\isamarkupfalse%
\ B{\isacharcolon}{\kern0pt}\ {\isachardoublequoteopen}{\isasymAnd}\ {\isasymtau}\ {\isacharcolon}{\kern0pt}{\isacharcolon}{\kern0pt}\ {\isasymAA}\ st{\isachardot}{\kern0pt}\ {\isacharquery}{\kern0pt}S{\isadigit{2}}\ {\isasymtau}\ {\isasymsubseteq}\ {\isacharquery}{\kern0pt}S{\isadigit{1}}\ {\isasymtau}{\isachardoublequoteclose}%
\endisatagproof
\isanewline}%
\SNIP{lemma:OclAllInstances-genericBrakePad-exec-8}{%
\isatagproof
\ \ \ \ \isakeywordONE{by}\isamarkupfalse%
\ safe%
\endisatagproof
\isanewline}%
\SNIP{lemma:OclAllInstances-genericBrakePad-exec-9}{%
\isatagproof
\ \ \isakeywordONE{have}\isamarkupfalse%
\ {\isachardoublequoteopen}{\isasymAnd}\ {\isasymtau}\ {\isacharcolon}{\kern0pt}{\isacharcolon}{\kern0pt}\ {\isasymAA}\ st{\isachardot}{\kern0pt}\ {\isacharquery}{\kern0pt}S{\isadigit{1}}\ {\isasymtau}\ {\isasymsubseteq}\ {\isacharquery}{\kern0pt}S{\isadigit{2}}\ {\isasymtau}{\isachardoublequoteclose}%
\endisatagproof
\isanewline}%
\SNIP{lemma:OclAllInstances-genericBrakePad-exec-10}{%
\isatagproof
\ \ \ \ \isakeywordONE{by}\isamarkupfalse%
\ force%
\endisatagproof
\isanewline}%
\SNIP{lemma:OclAllInstances-genericBrakePad-exec-11}{%
\isatagproof
\ \ \isakeywordTHREE{thus}\isamarkupfalse%
\ {\isacharquery}{\kern0pt}thesis%
\endisatagproof
\isanewline}%
\SNIP{lemma:OclAllInstances-genericBrakePad-exec-12}{%
\isatagproof
\ \ \ \ \isakeywordONE{by}\isamarkupfalse%
{\isacharparenleft}{\kern0pt}insert\ equalityI\ {\isacharbrackleft}{\kern0pt}OF\ B{\isacharbrackright}{\kern0pt}{\isacharcomma}{\kern0pt}\ simp{\isacharparenright}{\kern0pt}%
\endisatagproof
\isanewline}%
\SNIP{lemma:OclAllInstances-genericBrakePad-exec-13}{%
\isatagproof
\isakeywordONE{qed}\isamarkupfalse%
\endisatagproof
\isadelimproof
\endisadelimproof
}%
\SNIP{lemma:OclAllInstances-genericCAD-Model-exec-0}{%
\setisabellecontext{Brake{\isacharunderscore}{\kern0pt}System}%
\isakeywordONE{lemma}\isamarkupfalse%
\ OclAllInstances{\isacharunderscore}{\kern0pt}generic\isactrlsub C\isactrlsub A\isactrlsub D\isactrlsub {\isacharunderscore}{\kern0pt}\isactrlsub M\isactrlsub o\isactrlsub d\isactrlsub e\isactrlsub l{\isacharunderscore}{\kern0pt}exec{\isacharcolon}{\kern0pt}\isanewline}%
\SNIP{lemma:OclAllInstances-genericCAD-Model-exec-1}{%
\ \ \isakeywordTWO{fixes}\ pre{\isacharunderscore}{\kern0pt}post\ {\isacharcolon}{\kern0pt}{\isacharcolon}{\kern0pt}\ {\isachardoublequoteopen}{\isacharparenleft}{\kern0pt}{\isasymAA}{\isacharcomma}{\kern0pt}\ {\isasymAA}\ state{\isacharparenright}{\kern0pt}\ val{\isachardoublequoteclose}\isanewline}%
\SNIP{lemma:OclAllInstances-genericCAD-Model-exec-2}{%
\ \ \isakeywordTWO{shows}\ {\isachardoublequoteopen}OclAllInstances{\isacharunderscore}{\kern0pt}generic\ pre{\isacharunderscore}{\kern0pt}post\ CAD{\isacharunderscore}{\kern0pt}Model\ {\isacharequal}{\kern0pt}\isanewline}%
\SNIP{lemma:OclAllInstances-genericCAD-Model-exec-3}{%
\ \ \ \ \ \ \ \ \ \ {\isacharparenleft}{\kern0pt}{\isasymlambda}\ {\isasymtau}\ {\isacharcolon}{\kern0pt}{\isacharcolon}{\kern0pt}\ {\isasymAA}\ st{\isachardot}{\kern0pt}\ Abs{\isacharunderscore}{\kern0pt}Set\isactrlsub b\isactrlsub a\isactrlsub s\isactrlsub e\ {\isasymlfloor}{\isasymlfloor}Some\ {\isacharbackquote}{\kern0pt}\ CAD{\isacharunderscore}{\kern0pt}Model\ {\isacharbackquote}{\kern0pt}\ ran\ {\isacharparenleft}{\kern0pt}heap\ {\isacharparenleft}{\kern0pt}pre{\isacharunderscore}{\kern0pt}post\ {\isasymtau}{\isacharparenright}{\kern0pt}{\isacharparenright}{\kern0pt}{\isasymrfloor}{\isasymrfloor}{\isacharparenright}{\kern0pt}{\isachardoublequoteclose}\isanewline}%
\SNIP{lemma:OclAllInstances-genericCAD-Model-exec-4}{%
\isadelimproof
\endisadelimproof
\isatagproof
\isakeywordONE{proof}\isamarkupfalse%
\ {\isacharminus}{\kern0pt}%
\endisatagproof
\isanewline}%
\SNIP{lemma:OclAllInstances-genericCAD-Model-exec-5}{%
\isatagproof
\ \ \isakeywordONE{let}\isamarkupfalse%
\ {\isacharquery}{\kern0pt}S{\isadigit{1}}\ {\isacharequal}{\kern0pt}\ {\isachardoublequoteopen}{\isasymlambda}\ {\isasymtau}\ {\isacharcolon}{\kern0pt}{\isacharcolon}{\kern0pt}\ {\isasymAA}\ st{\isachardot}{\kern0pt}\ CAD{\isacharunderscore}{\kern0pt}Model\ {\isacharbackquote}{\kern0pt}\ ran\ {\isacharparenleft}{\kern0pt}heap\ {\isacharparenleft}{\kern0pt}pre{\isacharunderscore}{\kern0pt}post\ {\isasymtau}{\isacharparenright}{\kern0pt}{\isacharparenright}{\kern0pt}{\isachardoublequoteclose}%
\endisatagproof
\isanewline}%
\SNIP{lemma:OclAllInstances-genericCAD-Model-exec-6}{%
\isatagproof
\ \ \isakeywordONE{let}\isamarkupfalse%
\ {\isacharquery}{\kern0pt}S{\isadigit{2}}\ {\isacharequal}{\kern0pt}\ {\isachardoublequoteopen}{\isasymlambda}\ {\isasymtau}\ {\isacharcolon}{\kern0pt}{\isacharcolon}{\kern0pt}\ {\isasymAA}\ st{\isachardot}{\kern0pt}\ {\isacharquery}{\kern0pt}S{\isadigit{1}}\ {\isasymtau}\ {\isacharminus}{\kern0pt}\ {\isacharbraceleft}{\kern0pt}None{\isacharbraceright}{\kern0pt}{\isachardoublequoteclose}%
\endisatagproof
\isanewline}%
\SNIP{lemma:OclAllInstances-genericCAD-Model-exec-7}{%
\isatagproof
\ \ \isakeywordONE{have}\isamarkupfalse%
\ B{\isacharcolon}{\kern0pt}\ {\isachardoublequoteopen}{\isasymAnd}\ {\isasymtau}\ {\isacharcolon}{\kern0pt}{\isacharcolon}{\kern0pt}\ {\isasymAA}\ st{\isachardot}{\kern0pt}\ {\isacharquery}{\kern0pt}S{\isadigit{2}}\ {\isasymtau}\ {\isasymsubseteq}\ {\isacharquery}{\kern0pt}S{\isadigit{1}}\ {\isasymtau}{\isachardoublequoteclose}%
\endisatagproof
\isanewline}%
\SNIP{lemma:OclAllInstances-genericCAD-Model-exec-8}{%
\isatagproof
\ \ \ \ \isakeywordONE{by}\isamarkupfalse%
\ safe%
\endisatagproof
\isanewline}%
\SNIP{lemma:OclAllInstances-genericCAD-Model-exec-9}{%
\isatagproof
\ \ \isakeywordONE{have}\isamarkupfalse%
\ {\isachardoublequoteopen}{\isasymAnd}\ {\isasymtau}\ {\isacharcolon}{\kern0pt}{\isacharcolon}{\kern0pt}\ {\isasymAA}\ st{\isachardot}{\kern0pt}\ {\isacharquery}{\kern0pt}S{\isadigit{1}}\ {\isasymtau}\ {\isasymsubseteq}\ {\isacharquery}{\kern0pt}S{\isadigit{2}}\ {\isasymtau}{\isachardoublequoteclose}%
\endisatagproof
\isanewline}%
\SNIP{lemma:OclAllInstances-genericCAD-Model-exec-10}{%
\isatagproof
\ \ \ \ \isakeywordONE{by}\isamarkupfalse%
\ force%
\endisatagproof
\isanewline}%
\SNIP{lemma:OclAllInstances-genericCAD-Model-exec-11}{%
\isatagproof
\ \ \isakeywordTHREE{thus}\isamarkupfalse%
\ {\isacharquery}{\kern0pt}thesis%
\endisatagproof
\isanewline}%
\SNIP{lemma:OclAllInstances-genericCAD-Model-exec-12}{%
\isatagproof
\ \ \ \ \isakeywordONE{by}\isamarkupfalse%
{\isacharparenleft}{\kern0pt}insert\ equalityI\ {\isacharbrackleft}{\kern0pt}OF\ B{\isacharbrackright}{\kern0pt}{\isacharcomma}{\kern0pt}\ simp{\isacharparenright}{\kern0pt}%
\endisatagproof
\isanewline}%
\SNIP{lemma:OclAllInstances-genericCAD-Model-exec-13}{%
\isatagproof
\isakeywordONE{qed}\isamarkupfalse%
\endisatagproof
\isadelimproof
\endisadelimproof
}%
\SNIP{lemma:OclAllInstances-genericNamespace-exec-0}{%
\setisabellecontext{Brake{\isacharunderscore}{\kern0pt}System}%
\isakeywordONE{lemma}\isamarkupfalse%
\ OclAllInstances{\isacharunderscore}{\kern0pt}generic\isactrlsub N\isactrlsub a\isactrlsub m\isactrlsub e\isactrlsub s\isactrlsub p\isactrlsub a\isactrlsub c\isactrlsub e{\isacharunderscore}{\kern0pt}exec{\isacharcolon}{\kern0pt}\isanewline}%
\SNIP{lemma:OclAllInstances-genericNamespace-exec-1}{%
\ \ \isakeywordTWO{fixes}\ pre{\isacharunderscore}{\kern0pt}post\ {\isacharcolon}{\kern0pt}{\isacharcolon}{\kern0pt}\ {\isachardoublequoteopen}{\isacharparenleft}{\kern0pt}{\isasymAA}{\isacharcomma}{\kern0pt}\ {\isasymAA}\ state{\isacharparenright}{\kern0pt}\ val{\isachardoublequoteclose}\isanewline}%
\SNIP{lemma:OclAllInstances-genericNamespace-exec-2}{%
\ \ \isakeywordTWO{shows}\ {\isachardoublequoteopen}OclAllInstances{\isacharunderscore}{\kern0pt}generic\ pre{\isacharunderscore}{\kern0pt}post\ Namespace\ {\isacharequal}{\kern0pt}\isanewline}%
\SNIP{lemma:OclAllInstances-genericNamespace-exec-3}{%
\ \ \ \ \ \ \ \ \ \ {\isacharparenleft}{\kern0pt}{\isasymlambda}\ {\isasymtau}\ {\isacharcolon}{\kern0pt}{\isacharcolon}{\kern0pt}\ {\isasymAA}\ st{\isachardot}{\kern0pt}\ Abs{\isacharunderscore}{\kern0pt}Set\isactrlsub b\isactrlsub a\isactrlsub s\isactrlsub e\ {\isasymlfloor}{\isasymlfloor}Some\ {\isacharbackquote}{\kern0pt}\ Namespace\ {\isacharbackquote}{\kern0pt}\ ran\ {\isacharparenleft}{\kern0pt}heap\ {\isacharparenleft}{\kern0pt}pre{\isacharunderscore}{\kern0pt}post\ {\isasymtau}{\isacharparenright}{\kern0pt}{\isacharparenright}{\kern0pt}{\isasymrfloor}{\isasymrfloor}{\isacharparenright}{\kern0pt}{\isachardoublequoteclose}\isanewline}%
\SNIP{lemma:OclAllInstances-genericNamespace-exec-4}{%
\isadelimproof
\endisadelimproof
\isatagproof
\isakeywordONE{proof}\isamarkupfalse%
\ {\isacharminus}{\kern0pt}%
\endisatagproof
\isanewline}%
\SNIP{lemma:OclAllInstances-genericNamespace-exec-5}{%
\isatagproof
\ \ \isakeywordONE{let}\isamarkupfalse%
\ {\isacharquery}{\kern0pt}S{\isadigit{1}}\ {\isacharequal}{\kern0pt}\ {\isachardoublequoteopen}{\isasymlambda}\ {\isasymtau}\ {\isacharcolon}{\kern0pt}{\isacharcolon}{\kern0pt}\ {\isasymAA}\ st{\isachardot}{\kern0pt}\ Namespace\ {\isacharbackquote}{\kern0pt}\ ran\ {\isacharparenleft}{\kern0pt}heap\ {\isacharparenleft}{\kern0pt}pre{\isacharunderscore}{\kern0pt}post\ {\isasymtau}{\isacharparenright}{\kern0pt}{\isacharparenright}{\kern0pt}{\isachardoublequoteclose}%
\endisatagproof
\isanewline}%
\SNIP{lemma:OclAllInstances-genericNamespace-exec-6}{%
\isatagproof
\ \ \isakeywordONE{let}\isamarkupfalse%
\ {\isacharquery}{\kern0pt}S{\isadigit{2}}\ {\isacharequal}{\kern0pt}\ {\isachardoublequoteopen}{\isasymlambda}\ {\isasymtau}\ {\isacharcolon}{\kern0pt}{\isacharcolon}{\kern0pt}\ {\isasymAA}\ st{\isachardot}{\kern0pt}\ {\isacharquery}{\kern0pt}S{\isadigit{1}}\ {\isasymtau}\ {\isacharminus}{\kern0pt}\ {\isacharbraceleft}{\kern0pt}None{\isacharbraceright}{\kern0pt}{\isachardoublequoteclose}%
\endisatagproof
\isanewline}%
\SNIP{lemma:OclAllInstances-genericNamespace-exec-7}{%
\isatagproof
\ \ \isakeywordONE{have}\isamarkupfalse%
\ B{\isacharcolon}{\kern0pt}\ {\isachardoublequoteopen}{\isasymAnd}\ {\isasymtau}\ {\isacharcolon}{\kern0pt}{\isacharcolon}{\kern0pt}\ {\isasymAA}\ st{\isachardot}{\kern0pt}\ {\isacharquery}{\kern0pt}S{\isadigit{2}}\ {\isasymtau}\ {\isasymsubseteq}\ {\isacharquery}{\kern0pt}S{\isadigit{1}}\ {\isasymtau}{\isachardoublequoteclose}%
\endisatagproof
\isanewline}%
\SNIP{lemma:OclAllInstances-genericNamespace-exec-8}{%
\isatagproof
\ \ \ \ \isakeywordONE{by}\isamarkupfalse%
\ safe%
\endisatagproof
\isanewline}%
\SNIP{lemma:OclAllInstances-genericNamespace-exec-9}{%
\isatagproof
\ \ \isakeywordONE{have}\isamarkupfalse%
\ {\isachardoublequoteopen}{\isasymAnd}\ {\isasymtau}\ {\isacharcolon}{\kern0pt}{\isacharcolon}{\kern0pt}\ {\isasymAA}\ st{\isachardot}{\kern0pt}\ {\isacharquery}{\kern0pt}S{\isadigit{1}}\ {\isasymtau}\ {\isasymsubseteq}\ {\isacharquery}{\kern0pt}S{\isadigit{2}}\ {\isasymtau}{\isachardoublequoteclose}%
\endisatagproof
\isanewline}%
\SNIP{lemma:OclAllInstances-genericNamespace-exec-10}{%
\isatagproof
\ \ \ \ \isakeywordONE{by}\isamarkupfalse%
\ force%
\endisatagproof
\isanewline}%
\SNIP{lemma:OclAllInstances-genericNamespace-exec-11}{%
\isatagproof
\ \ \isakeywordTHREE{thus}\isamarkupfalse%
\ {\isacharquery}{\kern0pt}thesis%
\endisatagproof
\isanewline}%
\SNIP{lemma:OclAllInstances-genericNamespace-exec-12}{%
\isatagproof
\ \ \ \ \isakeywordONE{by}\isamarkupfalse%
{\isacharparenleft}{\kern0pt}insert\ equalityI\ {\isacharbrackleft}{\kern0pt}OF\ B{\isacharbrackright}{\kern0pt}{\isacharcomma}{\kern0pt}\ simp{\isacharparenright}{\kern0pt}%
\endisatagproof
\isanewline}%
\SNIP{lemma:OclAllInstances-genericNamespace-exec-13}{%
\isatagproof
\isakeywordONE{qed}\isamarkupfalse%
\endisatagproof
\isadelimproof
\endisadelimproof
}%
\SNIP{lemma:OclAllInstances-genericParameter-exec-0}{%
\setisabellecontext{Brake{\isacharunderscore}{\kern0pt}System}%
\isakeywordONE{lemma}\isamarkupfalse%
\ OclAllInstances{\isacharunderscore}{\kern0pt}generic\isactrlsub P\isactrlsub a\isactrlsub r\isactrlsub a\isactrlsub m\isactrlsub e\isactrlsub t\isactrlsub e\isactrlsub r{\isacharunderscore}{\kern0pt}exec{\isacharcolon}{\kern0pt}\isanewline}%
\SNIP{lemma:OclAllInstances-genericParameter-exec-1}{%
\ \ \isakeywordTWO{fixes}\ pre{\isacharunderscore}{\kern0pt}post\ {\isacharcolon}{\kern0pt}{\isacharcolon}{\kern0pt}\ {\isachardoublequoteopen}{\isacharparenleft}{\kern0pt}{\isasymAA}{\isacharcomma}{\kern0pt}\ {\isasymAA}\ state{\isacharparenright}{\kern0pt}\ val{\isachardoublequoteclose}\isanewline}%
\SNIP{lemma:OclAllInstances-genericParameter-exec-2}{%
\ \ \isakeywordTWO{shows}\ {\isachardoublequoteopen}OclAllInstances{\isacharunderscore}{\kern0pt}generic\ pre{\isacharunderscore}{\kern0pt}post\ Parameter\ {\isacharequal}{\kern0pt}\isanewline}%
\SNIP{lemma:OclAllInstances-genericParameter-exec-3}{%
\ \ \ \ \ \ \ \ \ \ {\isacharparenleft}{\kern0pt}{\isasymlambda}\ {\isasymtau}\ {\isacharcolon}{\kern0pt}{\isacharcolon}{\kern0pt}\ {\isasymAA}\ st{\isachardot}{\kern0pt}\ Abs{\isacharunderscore}{\kern0pt}Set\isactrlsub b\isactrlsub a\isactrlsub s\isactrlsub e\ {\isasymlfloor}{\isasymlfloor}Some\ {\isacharbackquote}{\kern0pt}\ Parameter\ {\isacharbackquote}{\kern0pt}\ ran\ {\isacharparenleft}{\kern0pt}heap\ {\isacharparenleft}{\kern0pt}pre{\isacharunderscore}{\kern0pt}post\ {\isasymtau}{\isacharparenright}{\kern0pt}{\isacharparenright}{\kern0pt}{\isasymrfloor}{\isasymrfloor}{\isacharparenright}{\kern0pt}{\isachardoublequoteclose}\isanewline}%
\SNIP{lemma:OclAllInstances-genericParameter-exec-4}{%
\isadelimproof
\endisadelimproof
\isatagproof
\isakeywordONE{proof}\isamarkupfalse%
\ {\isacharminus}{\kern0pt}%
\endisatagproof
\isanewline}%
\SNIP{lemma:OclAllInstances-genericParameter-exec-5}{%
\isatagproof
\ \ \isakeywordONE{let}\isamarkupfalse%
\ {\isacharquery}{\kern0pt}S{\isadigit{1}}\ {\isacharequal}{\kern0pt}\ {\isachardoublequoteopen}{\isasymlambda}\ {\isasymtau}\ {\isacharcolon}{\kern0pt}{\isacharcolon}{\kern0pt}\ {\isasymAA}\ st{\isachardot}{\kern0pt}\ Parameter\ {\isacharbackquote}{\kern0pt}\ ran\ {\isacharparenleft}{\kern0pt}heap\ {\isacharparenleft}{\kern0pt}pre{\isacharunderscore}{\kern0pt}post\ {\isasymtau}{\isacharparenright}{\kern0pt}{\isacharparenright}{\kern0pt}{\isachardoublequoteclose}%
\endisatagproof
\isanewline}%
\SNIP{lemma:OclAllInstances-genericParameter-exec-6}{%
\isatagproof
\ \ \isakeywordONE{let}\isamarkupfalse%
\ {\isacharquery}{\kern0pt}S{\isadigit{2}}\ {\isacharequal}{\kern0pt}\ {\isachardoublequoteopen}{\isasymlambda}\ {\isasymtau}\ {\isacharcolon}{\kern0pt}{\isacharcolon}{\kern0pt}\ {\isasymAA}\ st{\isachardot}{\kern0pt}\ {\isacharquery}{\kern0pt}S{\isadigit{1}}\ {\isasymtau}\ {\isacharminus}{\kern0pt}\ {\isacharbraceleft}{\kern0pt}None{\isacharbraceright}{\kern0pt}{\isachardoublequoteclose}%
\endisatagproof
\isanewline}%
\SNIP{lemma:OclAllInstances-genericParameter-exec-7}{%
\isatagproof
\ \ \isakeywordONE{have}\isamarkupfalse%
\ B{\isacharcolon}{\kern0pt}\ {\isachardoublequoteopen}{\isasymAnd}\ {\isasymtau}\ {\isacharcolon}{\kern0pt}{\isacharcolon}{\kern0pt}\ {\isasymAA}\ st{\isachardot}{\kern0pt}\ {\isacharquery}{\kern0pt}S{\isadigit{2}}\ {\isasymtau}\ {\isasymsubseteq}\ {\isacharquery}{\kern0pt}S{\isadigit{1}}\ {\isasymtau}{\isachardoublequoteclose}%
\endisatagproof
\isanewline}%
\SNIP{lemma:OclAllInstances-genericParameter-exec-8}{%
\isatagproof
\ \ \ \ \isakeywordONE{by}\isamarkupfalse%
\ safe%
\endisatagproof
\isanewline}%
\SNIP{lemma:OclAllInstances-genericParameter-exec-9}{%
\isatagproof
\ \ \isakeywordONE{have}\isamarkupfalse%
\ {\isachardoublequoteopen}{\isasymAnd}\ {\isasymtau}\ {\isacharcolon}{\kern0pt}{\isacharcolon}{\kern0pt}\ {\isasymAA}\ st{\isachardot}{\kern0pt}\ {\isacharquery}{\kern0pt}S{\isadigit{1}}\ {\isasymtau}\ {\isasymsubseteq}\ {\isacharquery}{\kern0pt}S{\isadigit{2}}\ {\isasymtau}{\isachardoublequoteclose}%
\endisatagproof
\isanewline}%
\SNIP{lemma:OclAllInstances-genericParameter-exec-10}{%
\isatagproof
\ \ \ \ \isakeywordONE{by}\isamarkupfalse%
\ force%
\endisatagproof
\isanewline}%
\SNIP{lemma:OclAllInstances-genericParameter-exec-11}{%
\isatagproof
\ \ \isakeywordTHREE{thus}\isamarkupfalse%
\ {\isacharquery}{\kern0pt}thesis%
\endisatagproof
\isanewline}%
\SNIP{lemma:OclAllInstances-genericParameter-exec-12}{%
\isatagproof
\ \ \ \ \isakeywordONE{by}\isamarkupfalse%
{\isacharparenleft}{\kern0pt}insert\ equalityI\ {\isacharbrackleft}{\kern0pt}OF\ B{\isacharbrackright}{\kern0pt}{\isacharcomma}{\kern0pt}\ simp{\isacharparenright}{\kern0pt}%
\endisatagproof
\isanewline}%
\SNIP{lemma:OclAllInstances-genericParameter-exec-13}{%
\isatagproof
\isakeywordONE{qed}\isamarkupfalse%
\endisatagproof
\isadelimproof
\endisadelimproof
}%
\SNIP{lemma:OclAllInstances-genericNumericParameter-exec-0}{%
\setisabellecontext{Brake{\isacharunderscore}{\kern0pt}System}%
\isakeywordONE{lemma}\isamarkupfalse%
\ OclAllInstances{\isacharunderscore}{\kern0pt}generic\isactrlsub N\isactrlsub u\isactrlsub m\isactrlsub e\isactrlsub r\isactrlsub i\isactrlsub c\isactrlsub P\isactrlsub a\isactrlsub r\isactrlsub a\isactrlsub m\isactrlsub e\isactrlsub t\isactrlsub e\isactrlsub r{\isacharunderscore}{\kern0pt}exec{\isacharcolon}{\kern0pt}\isanewline}%
\SNIP{lemma:OclAllInstances-genericNumericParameter-exec-1}{%
\ \ \isakeywordTWO{fixes}\ pre{\isacharunderscore}{\kern0pt}post\ {\isacharcolon}{\kern0pt}{\isacharcolon}{\kern0pt}\ {\isachardoublequoteopen}{\isacharparenleft}{\kern0pt}{\isasymAA}{\isacharcomma}{\kern0pt}\ {\isasymAA}\ state{\isacharparenright}{\kern0pt}\ val{\isachardoublequoteclose}\isanewline}%
\SNIP{lemma:OclAllInstances-genericNumericParameter-exec-2}{%
\ \ \isakeywordTWO{shows}\ {\isachardoublequoteopen}OclAllInstances{\isacharunderscore}{\kern0pt}generic\ pre{\isacharunderscore}{\kern0pt}post\ NumericParameter\ {\isacharequal}{\kern0pt}\isanewline}%
\SNIP{lemma:OclAllInstances-genericNumericParameter-exec-3}{%
\ \ \ \ \ \ \ \ \ \ {\isacharparenleft}{\kern0pt}{\isasymlambda}\ {\isasymtau}\ {\isacharcolon}{\kern0pt}{\isacharcolon}{\kern0pt}\ {\isasymAA}\ st{\isachardot}{\kern0pt}\isanewline}%
\SNIP{lemma:OclAllInstances-genericNumericParameter-exec-4}{%
\ \ \ \ \ \ \ \ \ \ \ \ Abs{\isacharunderscore}{\kern0pt}Set\isactrlsub b\isactrlsub a\isactrlsub s\isactrlsub e\ {\isasymlfloor}{\isasymlfloor}Some\ {\isacharbackquote}{\kern0pt}\ NumericParameter\ {\isacharbackquote}{\kern0pt}\ ran\ {\isacharparenleft}{\kern0pt}heap\ {\isacharparenleft}{\kern0pt}pre{\isacharunderscore}{\kern0pt}post\ {\isasymtau}{\isacharparenright}{\kern0pt}{\isacharparenright}{\kern0pt}{\isasymrfloor}{\isasymrfloor}{\isacharparenright}{\kern0pt}{\isachardoublequoteclose}\isanewline}%
\SNIP{lemma:OclAllInstances-genericNumericParameter-exec-5}{%
\isadelimproof
\endisadelimproof
\isatagproof
\isakeywordONE{proof}\isamarkupfalse%
\ {\isacharminus}{\kern0pt}%
\endisatagproof
\isanewline}%
\SNIP{lemma:OclAllInstances-genericNumericParameter-exec-6}{%
\isatagproof
\ \ \isakeywordONE{let}\isamarkupfalse%
\ {\isacharquery}{\kern0pt}S{\isadigit{1}}\ {\isacharequal}{\kern0pt}\ {\isachardoublequoteopen}{\isasymlambda}\ {\isasymtau}\ {\isacharcolon}{\kern0pt}{\isacharcolon}{\kern0pt}\ {\isasymAA}\ st{\isachardot}{\kern0pt}\ NumericParameter\ {\isacharbackquote}{\kern0pt}\ ran\ {\isacharparenleft}{\kern0pt}heap\ {\isacharparenleft}{\kern0pt}pre{\isacharunderscore}{\kern0pt}post\ {\isasymtau}{\isacharparenright}{\kern0pt}{\isacharparenright}{\kern0pt}{\isachardoublequoteclose}%
\endisatagproof
\isanewline}%
\SNIP{lemma:OclAllInstances-genericNumericParameter-exec-7}{%
\isatagproof
\ \ \isakeywordONE{let}\isamarkupfalse%
\ {\isacharquery}{\kern0pt}S{\isadigit{2}}\ {\isacharequal}{\kern0pt}\ {\isachardoublequoteopen}{\isasymlambda}\ {\isasymtau}\ {\isacharcolon}{\kern0pt}{\isacharcolon}{\kern0pt}\ {\isasymAA}\ st{\isachardot}{\kern0pt}\ {\isacharquery}{\kern0pt}S{\isadigit{1}}\ {\isasymtau}\ {\isacharminus}{\kern0pt}\ {\isacharbraceleft}{\kern0pt}None{\isacharbraceright}{\kern0pt}{\isachardoublequoteclose}%
\endisatagproof
\isanewline}%
\SNIP{lemma:OclAllInstances-genericNumericParameter-exec-8}{%
\isatagproof
\ \ \isakeywordONE{have}\isamarkupfalse%
\ B{\isacharcolon}{\kern0pt}\ {\isachardoublequoteopen}{\isasymAnd}\ {\isasymtau}\ {\isacharcolon}{\kern0pt}{\isacharcolon}{\kern0pt}\ {\isasymAA}\ st{\isachardot}{\kern0pt}\ {\isacharquery}{\kern0pt}S{\isadigit{2}}\ {\isasymtau}\ {\isasymsubseteq}\ {\isacharquery}{\kern0pt}S{\isadigit{1}}\ {\isasymtau}{\isachardoublequoteclose}%
\endisatagproof
\isanewline}%
\SNIP{lemma:OclAllInstances-genericNumericParameter-exec-9}{%
\isatagproof
\ \ \ \ \isakeywordONE{by}\isamarkupfalse%
\ safe%
\endisatagproof
\isanewline}%
\SNIP{lemma:OclAllInstances-genericNumericParameter-exec-10}{%
\isatagproof
\ \ \isakeywordONE{have}\isamarkupfalse%
\ {\isachardoublequoteopen}{\isasymAnd}\ {\isasymtau}\ {\isacharcolon}{\kern0pt}{\isacharcolon}{\kern0pt}\ {\isasymAA}\ st{\isachardot}{\kern0pt}\ {\isacharquery}{\kern0pt}S{\isadigit{1}}\ {\isasymtau}\ {\isasymsubseteq}\ {\isacharquery}{\kern0pt}S{\isadigit{2}}\ {\isasymtau}{\isachardoublequoteclose}%
\endisatagproof
\isanewline}%
\SNIP{lemma:OclAllInstances-genericNumericParameter-exec-11}{%
\isatagproof
\ \ \ \ \isakeywordONE{by}\isamarkupfalse%
\ force%
\endisatagproof
\isanewline}%
\SNIP{lemma:OclAllInstances-genericNumericParameter-exec-12}{%
\isatagproof
\ \ \isakeywordTHREE{thus}\isamarkupfalse%
\ {\isacharquery}{\kern0pt}thesis%
\endisatagproof
\isanewline}%
\SNIP{lemma:OclAllInstances-genericNumericParameter-exec-13}{%
\isatagproof
\ \ \ \ \isakeywordONE{by}\isamarkupfalse%
{\isacharparenleft}{\kern0pt}insert\ equalityI\ {\isacharbrackleft}{\kern0pt}OF\ B{\isacharbrackright}{\kern0pt}{\isacharcomma}{\kern0pt}\ simp{\isacharparenright}{\kern0pt}%
\endisatagproof
\isanewline}%
\SNIP{lemma:OclAllInstances-genericNumericParameter-exec-14}{%
\isatagproof
\isakeywordONE{qed}\isamarkupfalse%
\endisatagproof
\isadelimproof
\endisadelimproof
}%
\SNIP{lemma:OclAllInstances-genericStringParameter-exec-0}{%
\setisabellecontext{Brake{\isacharunderscore}{\kern0pt}System}%
\isakeywordONE{lemma}\isamarkupfalse%
\ OclAllInstances{\isacharunderscore}{\kern0pt}generic\isactrlsub S\isactrlsub t\isactrlsub r\isactrlsub i\isactrlsub n\isactrlsub g\isactrlsub P\isactrlsub a\isactrlsub r\isactrlsub a\isactrlsub m\isactrlsub e\isactrlsub t\isactrlsub e\isactrlsub r{\isacharunderscore}{\kern0pt}exec{\isacharcolon}{\kern0pt}\isanewline}%
\SNIP{lemma:OclAllInstances-genericStringParameter-exec-1}{%
\ \ \isakeywordTWO{fixes}\ pre{\isacharunderscore}{\kern0pt}post\ {\isacharcolon}{\kern0pt}{\isacharcolon}{\kern0pt}\ {\isachardoublequoteopen}{\isacharparenleft}{\kern0pt}{\isasymAA}{\isacharcomma}{\kern0pt}\ {\isasymAA}\ state{\isacharparenright}{\kern0pt}\ val{\isachardoublequoteclose}\isanewline}%
\SNIP{lemma:OclAllInstances-genericStringParameter-exec-2}{%
\ \ \isakeywordTWO{shows}\ {\isachardoublequoteopen}OclAllInstances{\isacharunderscore}{\kern0pt}generic\ pre{\isacharunderscore}{\kern0pt}post\ StringParameter\ {\isacharequal}{\kern0pt}\isanewline}%
\SNIP{lemma:OclAllInstances-genericStringParameter-exec-3}{%
\ \ \ \ \ \ \ \ \ \ {\isacharparenleft}{\kern0pt}{\isasymlambda}\ {\isasymtau}\ {\isacharcolon}{\kern0pt}{\isacharcolon}{\kern0pt}\ {\isasymAA}\ st{\isachardot}{\kern0pt}\isanewline}%
\SNIP{lemma:OclAllInstances-genericStringParameter-exec-4}{%
\ \ \ \ \ \ \ \ \ \ \ \ Abs{\isacharunderscore}{\kern0pt}Set\isactrlsub b\isactrlsub a\isactrlsub s\isactrlsub e\ {\isasymlfloor}{\isasymlfloor}Some\ {\isacharbackquote}{\kern0pt}\ StringParameter\ {\isacharbackquote}{\kern0pt}\ ran\ {\isacharparenleft}{\kern0pt}heap\ {\isacharparenleft}{\kern0pt}pre{\isacharunderscore}{\kern0pt}post\ {\isasymtau}{\isacharparenright}{\kern0pt}{\isacharparenright}{\kern0pt}{\isasymrfloor}{\isasymrfloor}{\isacharparenright}{\kern0pt}{\isachardoublequoteclose}\isanewline}%
\SNIP{lemma:OclAllInstances-genericStringParameter-exec-5}{%
\isadelimproof
\endisadelimproof
\isatagproof
\isakeywordONE{proof}\isamarkupfalse%
\ {\isacharminus}{\kern0pt}%
\endisatagproof
\isanewline}%
\SNIP{lemma:OclAllInstances-genericStringParameter-exec-6}{%
\isatagproof
\ \ \isakeywordONE{let}\isamarkupfalse%
\ {\isacharquery}{\kern0pt}S{\isadigit{1}}\ {\isacharequal}{\kern0pt}\ {\isachardoublequoteopen}{\isasymlambda}\ {\isasymtau}\ {\isacharcolon}{\kern0pt}{\isacharcolon}{\kern0pt}\ {\isasymAA}\ st{\isachardot}{\kern0pt}\ StringParameter\ {\isacharbackquote}{\kern0pt}\ ran\ {\isacharparenleft}{\kern0pt}heap\ {\isacharparenleft}{\kern0pt}pre{\isacharunderscore}{\kern0pt}post\ {\isasymtau}{\isacharparenright}{\kern0pt}{\isacharparenright}{\kern0pt}{\isachardoublequoteclose}%
\endisatagproof
\isanewline}%
\SNIP{lemma:OclAllInstances-genericStringParameter-exec-7}{%
\isatagproof
\ \ \isakeywordONE{let}\isamarkupfalse%
\ {\isacharquery}{\kern0pt}S{\isadigit{2}}\ {\isacharequal}{\kern0pt}\ {\isachardoublequoteopen}{\isasymlambda}\ {\isasymtau}\ {\isacharcolon}{\kern0pt}{\isacharcolon}{\kern0pt}\ {\isasymAA}\ st{\isachardot}{\kern0pt}\ {\isacharquery}{\kern0pt}S{\isadigit{1}}\ {\isasymtau}\ {\isacharminus}{\kern0pt}\ {\isacharbraceleft}{\kern0pt}None{\isacharbraceright}{\kern0pt}{\isachardoublequoteclose}%
\endisatagproof
\isanewline}%
\SNIP{lemma:OclAllInstances-genericStringParameter-exec-8}{%
\isatagproof
\ \ \isakeywordONE{have}\isamarkupfalse%
\ B{\isacharcolon}{\kern0pt}\ {\isachardoublequoteopen}{\isasymAnd}\ {\isasymtau}\ {\isacharcolon}{\kern0pt}{\isacharcolon}{\kern0pt}\ {\isasymAA}\ st{\isachardot}{\kern0pt}\ {\isacharquery}{\kern0pt}S{\isadigit{2}}\ {\isasymtau}\ {\isasymsubseteq}\ {\isacharquery}{\kern0pt}S{\isadigit{1}}\ {\isasymtau}{\isachardoublequoteclose}%
\endisatagproof
\isanewline}%
\SNIP{lemma:OclAllInstances-genericStringParameter-exec-9}{%
\isatagproof
\ \ \ \ \isakeywordONE{by}\isamarkupfalse%
\ safe%
\endisatagproof
\isanewline}%
\SNIP{lemma:OclAllInstances-genericStringParameter-exec-10}{%
\isatagproof
\ \ \isakeywordONE{have}\isamarkupfalse%
\ {\isachardoublequoteopen}{\isasymAnd}\ {\isasymtau}\ {\isacharcolon}{\kern0pt}{\isacharcolon}{\kern0pt}\ {\isasymAA}\ st{\isachardot}{\kern0pt}\ {\isacharquery}{\kern0pt}S{\isadigit{1}}\ {\isasymtau}\ {\isasymsubseteq}\ {\isacharquery}{\kern0pt}S{\isadigit{2}}\ {\isasymtau}{\isachardoublequoteclose}%
\endisatagproof
\isanewline}%
\SNIP{lemma:OclAllInstances-genericStringParameter-exec-11}{%
\isatagproof
\ \ \ \ \isakeywordONE{by}\isamarkupfalse%
\ force%
\endisatagproof
\isanewline}%
\SNIP{lemma:OclAllInstances-genericStringParameter-exec-12}{%
\isatagproof
\ \ \isakeywordTHREE{thus}\isamarkupfalse%
\ {\isacharquery}{\kern0pt}thesis%
\endisatagproof
\isanewline}%
\SNIP{lemma:OclAllInstances-genericStringParameter-exec-13}{%
\isatagproof
\ \ \ \ \isakeywordONE{by}\isamarkupfalse%
{\isacharparenleft}{\kern0pt}insert\ equalityI\ {\isacharbrackleft}{\kern0pt}OF\ B{\isacharbrackright}{\kern0pt}{\isacharcomma}{\kern0pt}\ simp{\isacharparenright}{\kern0pt}%
\endisatagproof
\isanewline}%
\SNIP{lemma:OclAllInstances-genericStringParameter-exec-14}{%
\isatagproof
\isakeywordONE{qed}\isamarkupfalse%
\endisatagproof
\isadelimproof
\endisadelimproof
}%
\SNIP{lemma:OclAllInstances-genericBooleanParameter-exec-0}{%
\setisabellecontext{Brake{\isacharunderscore}{\kern0pt}System}%
\isakeywordONE{lemma}\isamarkupfalse%
\ OclAllInstances{\isacharunderscore}{\kern0pt}generic\isactrlsub B\isactrlsub o\isactrlsub o\isactrlsub l\isactrlsub e\isactrlsub a\isactrlsub n\isactrlsub P\isactrlsub a\isactrlsub r\isactrlsub a\isactrlsub m\isactrlsub e\isactrlsub t\isactrlsub e\isactrlsub r{\isacharunderscore}{\kern0pt}exec{\isacharcolon}{\kern0pt}\isanewline}%
\SNIP{lemma:OclAllInstances-genericBooleanParameter-exec-1}{%
\ \ \isakeywordTWO{fixes}\ pre{\isacharunderscore}{\kern0pt}post\ {\isacharcolon}{\kern0pt}{\isacharcolon}{\kern0pt}\ {\isachardoublequoteopen}{\isacharparenleft}{\kern0pt}{\isasymAA}{\isacharcomma}{\kern0pt}\ {\isasymAA}\ state{\isacharparenright}{\kern0pt}\ val{\isachardoublequoteclose}\isanewline}%
\SNIP{lemma:OclAllInstances-genericBooleanParameter-exec-2}{%
\ \ \isakeywordTWO{shows}\ {\isachardoublequoteopen}OclAllInstances{\isacharunderscore}{\kern0pt}generic\ pre{\isacharunderscore}{\kern0pt}post\ BooleanParameter\ {\isacharequal}{\kern0pt}\isanewline}%
\SNIP{lemma:OclAllInstances-genericBooleanParameter-exec-3}{%
\ \ \ \ \ \ \ \ \ \ {\isacharparenleft}{\kern0pt}{\isasymlambda}\ {\isasymtau}\ {\isacharcolon}{\kern0pt}{\isacharcolon}{\kern0pt}\ {\isasymAA}\ st{\isachardot}{\kern0pt}\isanewline}%
\SNIP{lemma:OclAllInstances-genericBooleanParameter-exec-4}{%
\ \ \ \ \ \ \ \ \ \ \ \ Abs{\isacharunderscore}{\kern0pt}Set\isactrlsub b\isactrlsub a\isactrlsub s\isactrlsub e\ {\isasymlfloor}{\isasymlfloor}Some\ {\isacharbackquote}{\kern0pt}\ BooleanParameter\ {\isacharbackquote}{\kern0pt}\ ran\ {\isacharparenleft}{\kern0pt}heap\ {\isacharparenleft}{\kern0pt}pre{\isacharunderscore}{\kern0pt}post\ {\isasymtau}{\isacharparenright}{\kern0pt}{\isacharparenright}{\kern0pt}{\isasymrfloor}{\isasymrfloor}{\isacharparenright}{\kern0pt}{\isachardoublequoteclose}\isanewline}%
\SNIP{lemma:OclAllInstances-genericBooleanParameter-exec-5}{%
\isadelimproof
\endisadelimproof
\isatagproof
\isakeywordONE{proof}\isamarkupfalse%
\ {\isacharminus}{\kern0pt}%
\endisatagproof
\isanewline}%
\SNIP{lemma:OclAllInstances-genericBooleanParameter-exec-6}{%
\isatagproof
\ \ \isakeywordONE{let}\isamarkupfalse%
\ {\isacharquery}{\kern0pt}S{\isadigit{1}}\ {\isacharequal}{\kern0pt}\ {\isachardoublequoteopen}{\isasymlambda}\ {\isasymtau}\ {\isacharcolon}{\kern0pt}{\isacharcolon}{\kern0pt}\ {\isasymAA}\ st{\isachardot}{\kern0pt}\ BooleanParameter\ {\isacharbackquote}{\kern0pt}\ ran\ {\isacharparenleft}{\kern0pt}heap\ {\isacharparenleft}{\kern0pt}pre{\isacharunderscore}{\kern0pt}post\ {\isasymtau}{\isacharparenright}{\kern0pt}{\isacharparenright}{\kern0pt}{\isachardoublequoteclose}%
\endisatagproof
\isanewline}%
\SNIP{lemma:OclAllInstances-genericBooleanParameter-exec-7}{%
\isatagproof
\ \ \isakeywordONE{let}\isamarkupfalse%
\ {\isacharquery}{\kern0pt}S{\isadigit{2}}\ {\isacharequal}{\kern0pt}\ {\isachardoublequoteopen}{\isasymlambda}\ {\isasymtau}\ {\isacharcolon}{\kern0pt}{\isacharcolon}{\kern0pt}\ {\isasymAA}\ st{\isachardot}{\kern0pt}\ {\isacharquery}{\kern0pt}S{\isadigit{1}}\ {\isasymtau}\ {\isacharminus}{\kern0pt}\ {\isacharbraceleft}{\kern0pt}None{\isacharbraceright}{\kern0pt}{\isachardoublequoteclose}%
\endisatagproof
\isanewline}%
\SNIP{lemma:OclAllInstances-genericBooleanParameter-exec-8}{%
\isatagproof
\ \ \isakeywordONE{have}\isamarkupfalse%
\ B{\isacharcolon}{\kern0pt}\ {\isachardoublequoteopen}{\isasymAnd}\ {\isasymtau}\ {\isacharcolon}{\kern0pt}{\isacharcolon}{\kern0pt}\ {\isasymAA}\ st{\isachardot}{\kern0pt}\ {\isacharquery}{\kern0pt}S{\isadigit{2}}\ {\isasymtau}\ {\isasymsubseteq}\ {\isacharquery}{\kern0pt}S{\isadigit{1}}\ {\isasymtau}{\isachardoublequoteclose}%
\endisatagproof
\isanewline}%
\SNIP{lemma:OclAllInstances-genericBooleanParameter-exec-9}{%
\isatagproof
\ \ \ \ \isakeywordONE{by}\isamarkupfalse%
\ safe%
\endisatagproof
\isanewline}%
\SNIP{lemma:OclAllInstances-genericBooleanParameter-exec-10}{%
\isatagproof
\ \ \isakeywordONE{have}\isamarkupfalse%
\ {\isachardoublequoteopen}{\isasymAnd}\ {\isasymtau}\ {\isacharcolon}{\kern0pt}{\isacharcolon}{\kern0pt}\ {\isasymAA}\ st{\isachardot}{\kern0pt}\ {\isacharquery}{\kern0pt}S{\isadigit{1}}\ {\isasymtau}\ {\isasymsubseteq}\ {\isacharquery}{\kern0pt}S{\isadigit{2}}\ {\isasymtau}{\isachardoublequoteclose}%
\endisatagproof
\isanewline}%
\SNIP{lemma:OclAllInstances-genericBooleanParameter-exec-11}{%
\isatagproof
\ \ \ \ \isakeywordONE{by}\isamarkupfalse%
\ force%
\endisatagproof
\isanewline}%
\SNIP{lemma:OclAllInstances-genericBooleanParameter-exec-12}{%
\isatagproof
\ \ \isakeywordTHREE{thus}\isamarkupfalse%
\ {\isacharquery}{\kern0pt}thesis%
\endisatagproof
\isanewline}%
\SNIP{lemma:OclAllInstances-genericBooleanParameter-exec-13}{%
\isatagproof
\ \ \ \ \isakeywordONE{by}\isamarkupfalse%
{\isacharparenleft}{\kern0pt}insert\ equalityI\ {\isacharbrackleft}{\kern0pt}OF\ B{\isacharbrackright}{\kern0pt}{\isacharcomma}{\kern0pt}\ simp{\isacharparenright}{\kern0pt}%
\endisatagproof
\isanewline}%
\SNIP{lemma:OclAllInstances-genericBooleanParameter-exec-14}{%
\isatagproof
\isakeywordONE{qed}\isamarkupfalse%
\endisatagproof
\isadelimproof
\endisadelimproof
}%
\SNIP{lemma:OclAllInstances-at-postBrakeSystem-exec-0}{%
\setisabellecontext{Brake{\isacharunderscore}{\kern0pt}System}%
\isakeywordONE{lemma}\isamarkupfalse%
\ OclAllInstances{\isacharunderscore}{\kern0pt}at{\isacharunderscore}{\kern0pt}post\isactrlsub B\isactrlsub r\isactrlsub a\isactrlsub k\isactrlsub e\isactrlsub S\isactrlsub y\isactrlsub s\isactrlsub t\isactrlsub e\isactrlsub m{\isacharunderscore}{\kern0pt}exec{\isacharcolon}{\kern0pt}\isanewline}%
\SNIP{lemma:OclAllInstances-at-postBrakeSystem-exec-1}{%
\ \ {\isachardoublequoteopen}BrakeSystem\ {\isachardot}{\kern0pt}allInstances{\isacharparenleft}{\kern0pt}{\isacharparenright}{\kern0pt}\ {\isacharequal}{\kern0pt}\isanewline}%
\SNIP{lemma:OclAllInstances-at-postBrakeSystem-exec-2}{%
\ \ \ \ \ \ \ \ {\isacharparenleft}{\kern0pt}{\isasymlambda}\ {\isasymtau}\ {\isacharcolon}{\kern0pt}{\isacharcolon}{\kern0pt}\ {\isasymAA}\ st{\isachardot}{\kern0pt}\ Abs{\isacharunderscore}{\kern0pt}Set\isactrlsub b\isactrlsub a\isactrlsub s\isactrlsub e\ {\isasymlfloor}{\isasymlfloor}Some\ {\isacharbackquote}{\kern0pt}\ BrakeSystem\ {\isacharbackquote}{\kern0pt}\ ran\ {\isacharparenleft}{\kern0pt}heap\ {\isacharparenleft}{\kern0pt}post\isactrlsub s\isactrlsub t\isactrlsub a\isactrlsub t\isactrlsub e\ {\isasymtau}{\isacharparenright}{\kern0pt}{\isacharparenright}{\kern0pt}{\isasymrfloor}{\isasymrfloor}{\isacharparenright}{\kern0pt}{\isachardoublequoteclose}\isadelimproof
\endisadelimproof
\isanewline}%
\SNIP{lemma:OclAllInstances-at-postBrakeSystem-exec-3}{%
\isadelimproof
\ \ \endisadelimproof
\isatagproof
\isakeywordONE{unfolding}\isamarkupfalse%
\ OclAllInstances{\isacharunderscore}{\kern0pt}at{\isacharunderscore}{\kern0pt}post{\isacharunderscore}{\kern0pt}def\ post\isactrlsub s\isactrlsub t\isactrlsub a\isactrlsub t\isactrlsub e{\isacharunderscore}{\kern0pt}def%
\endisatagproof
\isanewline}%
\SNIP{lemma:OclAllInstances-at-postBrakeSystem-exec-4}{%
\isatagproof
\ \ \isakeywordONE{by}\isamarkupfalse%
{\isacharparenleft}{\kern0pt}rule\ OclAllInstances{\isacharunderscore}{\kern0pt}generic\isactrlsub B\isactrlsub r\isactrlsub a\isactrlsub k\isactrlsub e\isactrlsub S\isactrlsub y\isactrlsub s\isactrlsub t\isactrlsub e\isactrlsub m{\isacharunderscore}{\kern0pt}exec{\isacharparenright}{\kern0pt}\endisatagproof
\isadelimproof
\endisadelimproof
}%
\SNIP{lemma:OclAllInstances-at-postBrakeComponent-exec-0}{%
\setisabellecontext{Brake{\isacharunderscore}{\kern0pt}System}%
\isakeywordONE{lemma}\isamarkupfalse%
\ OclAllInstances{\isacharunderscore}{\kern0pt}at{\isacharunderscore}{\kern0pt}post\isactrlsub B\isactrlsub r\isactrlsub a\isactrlsub k\isactrlsub e\isactrlsub C\isactrlsub o\isactrlsub m\isactrlsub p\isactrlsub o\isactrlsub n\isactrlsub e\isactrlsub n\isactrlsub t{\isacharunderscore}{\kern0pt}exec{\isacharcolon}{\kern0pt}\isanewline}%
\SNIP{lemma:OclAllInstances-at-postBrakeComponent-exec-1}{%
\ \ {\isachardoublequoteopen}BrakeComponent\ {\isachardot}{\kern0pt}allInstances{\isacharparenleft}{\kern0pt}{\isacharparenright}{\kern0pt}\ {\isacharequal}{\kern0pt}\isanewline}%
\SNIP{lemma:OclAllInstances-at-postBrakeComponent-exec-2}{%
\ \ \ \ \ \ \ \ {\isacharparenleft}{\kern0pt}{\isasymlambda}\ {\isasymtau}\ {\isacharcolon}{\kern0pt}{\isacharcolon}{\kern0pt}\ {\isasymAA}\ st{\isachardot}{\kern0pt}\isanewline}%
\SNIP{lemma:OclAllInstances-at-postBrakeComponent-exec-3}{%
\ \ \ \ \ \ \ \ \ \ Abs{\isacharunderscore}{\kern0pt}Set\isactrlsub b\isactrlsub a\isactrlsub s\isactrlsub e\ {\isasymlfloor}{\isasymlfloor}Some\ {\isacharbackquote}{\kern0pt}\ BrakeComponent\ {\isacharbackquote}{\kern0pt}\ ran\ {\isacharparenleft}{\kern0pt}heap\ {\isacharparenleft}{\kern0pt}post\isactrlsub s\isactrlsub t\isactrlsub a\isactrlsub t\isactrlsub e\ {\isasymtau}{\isacharparenright}{\kern0pt}{\isacharparenright}{\kern0pt}{\isasymrfloor}{\isasymrfloor}{\isacharparenright}{\kern0pt}{\isachardoublequoteclose}\isadelimproof
\endisadelimproof
\isanewline}%
\SNIP{lemma:OclAllInstances-at-postBrakeComponent-exec-4}{%
\isadelimproof
\ \ \endisadelimproof
\isatagproof
\isakeywordONE{unfolding}\isamarkupfalse%
\ OclAllInstances{\isacharunderscore}{\kern0pt}at{\isacharunderscore}{\kern0pt}post{\isacharunderscore}{\kern0pt}def\ post\isactrlsub s\isactrlsub t\isactrlsub a\isactrlsub t\isactrlsub e{\isacharunderscore}{\kern0pt}def%
\endisatagproof
\isanewline}%
\SNIP{lemma:OclAllInstances-at-postBrakeComponent-exec-5}{%
\isatagproof
\ \ \isakeywordONE{by}\isamarkupfalse%
{\isacharparenleft}{\kern0pt}rule\ OclAllInstances{\isacharunderscore}{\kern0pt}generic\isactrlsub B\isactrlsub r\isactrlsub a\isactrlsub k\isactrlsub e\isactrlsub C\isactrlsub o\isactrlsub m\isactrlsub p\isactrlsub o\isactrlsub n\isactrlsub e\isactrlsub n\isactrlsub t{\isacharunderscore}{\kern0pt}exec{\isacharparenright}{\kern0pt}\endisatagproof
\isadelimproof
\endisadelimproof
}%
\SNIP{lemma:OclAllInstances-at-postABSSensor-exec-0}{%
\setisabellecontext{Brake{\isacharunderscore}{\kern0pt}System}%
\isakeywordONE{lemma}\isamarkupfalse%
\ OclAllInstances{\isacharunderscore}{\kern0pt}at{\isacharunderscore}{\kern0pt}post\isactrlsub A\isactrlsub B\isactrlsub S\isactrlsub S\isactrlsub e\isactrlsub n\isactrlsub s\isactrlsub o\isactrlsub r{\isacharunderscore}{\kern0pt}exec{\isacharcolon}{\kern0pt}\isanewline}%
\SNIP{lemma:OclAllInstances-at-postABSSensor-exec-1}{%
\ \ {\isachardoublequoteopen}ABSSensor\ {\isachardot}{\kern0pt}allInstances{\isacharparenleft}{\kern0pt}{\isacharparenright}{\kern0pt}\ {\isacharequal}{\kern0pt}\isanewline}%
\SNIP{lemma:OclAllInstances-at-postABSSensor-exec-2}{%
\ \ \ \ \ \ \ \ {\isacharparenleft}{\kern0pt}{\isasymlambda}\ {\isasymtau}\ {\isacharcolon}{\kern0pt}{\isacharcolon}{\kern0pt}\ {\isasymAA}\ st{\isachardot}{\kern0pt}\ Abs{\isacharunderscore}{\kern0pt}Set\isactrlsub b\isactrlsub a\isactrlsub s\isactrlsub e\ {\isasymlfloor}{\isasymlfloor}Some\ {\isacharbackquote}{\kern0pt}\ ABSSensor\ {\isacharbackquote}{\kern0pt}\ ran\ {\isacharparenleft}{\kern0pt}heap\ {\isacharparenleft}{\kern0pt}post\isactrlsub s\isactrlsub t\isactrlsub a\isactrlsub t\isactrlsub e\ {\isasymtau}{\isacharparenright}{\kern0pt}{\isacharparenright}{\kern0pt}{\isasymrfloor}{\isasymrfloor}{\isacharparenright}{\kern0pt}{\isachardoublequoteclose}\isadelimproof
\endisadelimproof
\isanewline}%
\SNIP{lemma:OclAllInstances-at-postABSSensor-exec-3}{%
\isadelimproof
\ \ \endisadelimproof
\isatagproof
\isakeywordONE{unfolding}\isamarkupfalse%
\ OclAllInstances{\isacharunderscore}{\kern0pt}at{\isacharunderscore}{\kern0pt}post{\isacharunderscore}{\kern0pt}def\ post\isactrlsub s\isactrlsub t\isactrlsub a\isactrlsub t\isactrlsub e{\isacharunderscore}{\kern0pt}def%
\endisatagproof
\isanewline}%
\SNIP{lemma:OclAllInstances-at-postABSSensor-exec-4}{%
\isatagproof
\ \ \isakeywordONE{by}\isamarkupfalse%
{\isacharparenleft}{\kern0pt}rule\ OclAllInstances{\isacharunderscore}{\kern0pt}generic\isactrlsub A\isactrlsub B\isactrlsub S\isactrlsub S\isactrlsub e\isactrlsub n\isactrlsub s\isactrlsub o\isactrlsub r{\isacharunderscore}{\kern0pt}exec{\isacharparenright}{\kern0pt}\endisatagproof
\isadelimproof
\endisadelimproof
}%
\SNIP{lemma:OclAllInstances-at-postBrakeCaliper-exec-0}{%
\setisabellecontext{Brake{\isacharunderscore}{\kern0pt}System}%
\isakeywordONE{lemma}\isamarkupfalse%
\ OclAllInstances{\isacharunderscore}{\kern0pt}at{\isacharunderscore}{\kern0pt}post\isactrlsub B\isactrlsub r\isactrlsub a\isactrlsub k\isactrlsub e\isactrlsub C\isactrlsub a\isactrlsub l\isactrlsub i\isactrlsub p\isactrlsub e\isactrlsub r{\isacharunderscore}{\kern0pt}exec{\isacharcolon}{\kern0pt}\isanewline}%
\SNIP{lemma:OclAllInstances-at-postBrakeCaliper-exec-1}{%
\ \ {\isachardoublequoteopen}BrakeCaliper\ {\isachardot}{\kern0pt}allInstances{\isacharparenleft}{\kern0pt}{\isacharparenright}{\kern0pt}\ {\isacharequal}{\kern0pt}\isanewline}%
\SNIP{lemma:OclAllInstances-at-postBrakeCaliper-exec-2}{%
\ \ \ \ \ \ \ \ {\isacharparenleft}{\kern0pt}{\isasymlambda}\ {\isasymtau}\ {\isacharcolon}{\kern0pt}{\isacharcolon}{\kern0pt}\ {\isasymAA}\ st{\isachardot}{\kern0pt}\ Abs{\isacharunderscore}{\kern0pt}Set\isactrlsub b\isactrlsub a\isactrlsub s\isactrlsub e\ {\isasymlfloor}{\isasymlfloor}Some\ {\isacharbackquote}{\kern0pt}\ BrakeCaliper\ {\isacharbackquote}{\kern0pt}\ ran\ {\isacharparenleft}{\kern0pt}heap\ {\isacharparenleft}{\kern0pt}post\isactrlsub s\isactrlsub t\isactrlsub a\isactrlsub t\isactrlsub e\ {\isasymtau}{\isacharparenright}{\kern0pt}{\isacharparenright}{\kern0pt}{\isasymrfloor}{\isasymrfloor}{\isacharparenright}{\kern0pt}{\isachardoublequoteclose}\isadelimproof
\endisadelimproof
\isanewline}%
\SNIP{lemma:OclAllInstances-at-postBrakeCaliper-exec-3}{%
\isadelimproof
\ \ \endisadelimproof
\isatagproof
\isakeywordONE{unfolding}\isamarkupfalse%
\ OclAllInstances{\isacharunderscore}{\kern0pt}at{\isacharunderscore}{\kern0pt}post{\isacharunderscore}{\kern0pt}def\ post\isactrlsub s\isactrlsub t\isactrlsub a\isactrlsub t\isactrlsub e{\isacharunderscore}{\kern0pt}def%
\endisatagproof
\isanewline}%
\SNIP{lemma:OclAllInstances-at-postBrakeCaliper-exec-4}{%
\isatagproof
\ \ \isakeywordONE{by}\isamarkupfalse%
{\isacharparenleft}{\kern0pt}rule\ OclAllInstances{\isacharunderscore}{\kern0pt}generic\isactrlsub B\isactrlsub r\isactrlsub a\isactrlsub k\isactrlsub e\isactrlsub C\isactrlsub a\isactrlsub l\isactrlsub i\isactrlsub p\isactrlsub e\isactrlsub r{\isacharunderscore}{\kern0pt}exec{\isacharparenright}{\kern0pt}\endisatagproof
\isadelimproof
\endisadelimproof
}%
\SNIP{lemma:OclAllInstances-at-postBrakeHose-exec-0}{%
\setisabellecontext{Brake{\isacharunderscore}{\kern0pt}System}%
\isakeywordONE{lemma}\isamarkupfalse%
\ OclAllInstances{\isacharunderscore}{\kern0pt}at{\isacharunderscore}{\kern0pt}post\isactrlsub B\isactrlsub r\isactrlsub a\isactrlsub k\isactrlsub e\isactrlsub H\isactrlsub o\isactrlsub s\isactrlsub e{\isacharunderscore}{\kern0pt}exec{\isacharcolon}{\kern0pt}\isanewline}%
\SNIP{lemma:OclAllInstances-at-postBrakeHose-exec-1}{%
\ \ {\isachardoublequoteopen}BrakeHose\ {\isachardot}{\kern0pt}allInstances{\isacharparenleft}{\kern0pt}{\isacharparenright}{\kern0pt}\ {\isacharequal}{\kern0pt}\isanewline}%
\SNIP{lemma:OclAllInstances-at-postBrakeHose-exec-2}{%
\ \ \ \ \ \ \ \ {\isacharparenleft}{\kern0pt}{\isasymlambda}\ {\isasymtau}\ {\isacharcolon}{\kern0pt}{\isacharcolon}{\kern0pt}\ {\isasymAA}\ st{\isachardot}{\kern0pt}\ Abs{\isacharunderscore}{\kern0pt}Set\isactrlsub b\isactrlsub a\isactrlsub s\isactrlsub e\ {\isasymlfloor}{\isasymlfloor}Some\ {\isacharbackquote}{\kern0pt}\ BrakeHose\ {\isacharbackquote}{\kern0pt}\ ran\ {\isacharparenleft}{\kern0pt}heap\ {\isacharparenleft}{\kern0pt}post\isactrlsub s\isactrlsub t\isactrlsub a\isactrlsub t\isactrlsub e\ {\isasymtau}{\isacharparenright}{\kern0pt}{\isacharparenright}{\kern0pt}{\isasymrfloor}{\isasymrfloor}{\isacharparenright}{\kern0pt}{\isachardoublequoteclose}\isadelimproof
\endisadelimproof
\isanewline}%
\SNIP{lemma:OclAllInstances-at-postBrakeHose-exec-3}{%
\isadelimproof
\ \ \endisadelimproof
\isatagproof
\isakeywordONE{unfolding}\isamarkupfalse%
\ OclAllInstances{\isacharunderscore}{\kern0pt}at{\isacharunderscore}{\kern0pt}post{\isacharunderscore}{\kern0pt}def\ post\isactrlsub s\isactrlsub t\isactrlsub a\isactrlsub t\isactrlsub e{\isacharunderscore}{\kern0pt}def%
\endisatagproof
\isanewline}%
\SNIP{lemma:OclAllInstances-at-postBrakeHose-exec-4}{%
\isatagproof
\ \ \isakeywordONE{by}\isamarkupfalse%
{\isacharparenleft}{\kern0pt}rule\ OclAllInstances{\isacharunderscore}{\kern0pt}generic\isactrlsub B\isactrlsub r\isactrlsub a\isactrlsub k\isactrlsub e\isactrlsub H\isactrlsub o\isactrlsub s\isactrlsub e{\isacharunderscore}{\kern0pt}exec{\isacharparenright}{\kern0pt}\endisatagproof
\isadelimproof
\endisadelimproof
}%
\SNIP{lemma:OclAllInstances-at-postBrakeDisk-exec-0}{%
\setisabellecontext{Brake{\isacharunderscore}{\kern0pt}System}%
\isakeywordONE{lemma}\isamarkupfalse%
\ OclAllInstances{\isacharunderscore}{\kern0pt}at{\isacharunderscore}{\kern0pt}post\isactrlsub B\isactrlsub r\isactrlsub a\isactrlsub k\isactrlsub e\isactrlsub D\isactrlsub i\isactrlsub s\isactrlsub k{\isacharunderscore}{\kern0pt}exec{\isacharcolon}{\kern0pt}\isanewline}%
\SNIP{lemma:OclAllInstances-at-postBrakeDisk-exec-1}{%
\ \ {\isachardoublequoteopen}BrakeDisk\ {\isachardot}{\kern0pt}allInstances{\isacharparenleft}{\kern0pt}{\isacharparenright}{\kern0pt}\ {\isacharequal}{\kern0pt}\isanewline}%
\SNIP{lemma:OclAllInstances-at-postBrakeDisk-exec-2}{%
\ \ \ \ \ \ \ \ {\isacharparenleft}{\kern0pt}{\isasymlambda}\ {\isasymtau}\ {\isacharcolon}{\kern0pt}{\isacharcolon}{\kern0pt}\ {\isasymAA}\ st{\isachardot}{\kern0pt}\ Abs{\isacharunderscore}{\kern0pt}Set\isactrlsub b\isactrlsub a\isactrlsub s\isactrlsub e\ {\isasymlfloor}{\isasymlfloor}Some\ {\isacharbackquote}{\kern0pt}\ BrakeDisk\ {\isacharbackquote}{\kern0pt}\ ran\ {\isacharparenleft}{\kern0pt}heap\ {\isacharparenleft}{\kern0pt}post\isactrlsub s\isactrlsub t\isactrlsub a\isactrlsub t\isactrlsub e\ {\isasymtau}{\isacharparenright}{\kern0pt}{\isacharparenright}{\kern0pt}{\isasymrfloor}{\isasymrfloor}{\isacharparenright}{\kern0pt}{\isachardoublequoteclose}\isadelimproof
\endisadelimproof
\isanewline}%
\SNIP{lemma:OclAllInstances-at-postBrakeDisk-exec-3}{%
\isadelimproof
\ \ \endisadelimproof
\isatagproof
\isakeywordONE{unfolding}\isamarkupfalse%
\ OclAllInstances{\isacharunderscore}{\kern0pt}at{\isacharunderscore}{\kern0pt}post{\isacharunderscore}{\kern0pt}def\ post\isactrlsub s\isactrlsub t\isactrlsub a\isactrlsub t\isactrlsub e{\isacharunderscore}{\kern0pt}def%
\endisatagproof
\isanewline}%
\SNIP{lemma:OclAllInstances-at-postBrakeDisk-exec-4}{%
\isatagproof
\ \ \isakeywordONE{by}\isamarkupfalse%
{\isacharparenleft}{\kern0pt}rule\ OclAllInstances{\isacharunderscore}{\kern0pt}generic\isactrlsub B\isactrlsub r\isactrlsub a\isactrlsub k\isactrlsub e\isactrlsub D\isactrlsub i\isactrlsub s\isactrlsub k{\isacharunderscore}{\kern0pt}exec{\isacharparenright}{\kern0pt}\endisatagproof
\isadelimproof
\endisadelimproof
}%
\SNIP{lemma:OclAllInstances-at-postBrakePad-exec-0}{%
\setisabellecontext{Brake{\isacharunderscore}{\kern0pt}System}%
\isakeywordONE{lemma}\isamarkupfalse%
\ OclAllInstances{\isacharunderscore}{\kern0pt}at{\isacharunderscore}{\kern0pt}post\isactrlsub B\isactrlsub r\isactrlsub a\isactrlsub k\isactrlsub e\isactrlsub P\isactrlsub a\isactrlsub d{\isacharunderscore}{\kern0pt}exec{\isacharcolon}{\kern0pt}\isanewline}%
\SNIP{lemma:OclAllInstances-at-postBrakePad-exec-1}{%
\ \ {\isachardoublequoteopen}BrakePad\ {\isachardot}{\kern0pt}allInstances{\isacharparenleft}{\kern0pt}{\isacharparenright}{\kern0pt}\ {\isacharequal}{\kern0pt}\isanewline}%
\SNIP{lemma:OclAllInstances-at-postBrakePad-exec-2}{%
\ \ \ \ \ \ \ \ {\isacharparenleft}{\kern0pt}{\isasymlambda}\ {\isasymtau}\ {\isacharcolon}{\kern0pt}{\isacharcolon}{\kern0pt}\ {\isasymAA}\ st{\isachardot}{\kern0pt}\ Abs{\isacharunderscore}{\kern0pt}Set\isactrlsub b\isactrlsub a\isactrlsub s\isactrlsub e\ {\isasymlfloor}{\isasymlfloor}Some\ {\isacharbackquote}{\kern0pt}\ BrakePad\ {\isacharbackquote}{\kern0pt}\ ran\ {\isacharparenleft}{\kern0pt}heap\ {\isacharparenleft}{\kern0pt}post\isactrlsub s\isactrlsub t\isactrlsub a\isactrlsub t\isactrlsub e\ {\isasymtau}{\isacharparenright}{\kern0pt}{\isacharparenright}{\kern0pt}{\isasymrfloor}{\isasymrfloor}{\isacharparenright}{\kern0pt}{\isachardoublequoteclose}\isadelimproof
\endisadelimproof
\isanewline}%
\SNIP{lemma:OclAllInstances-at-postBrakePad-exec-3}{%
\isadelimproof
\ \ \endisadelimproof
\isatagproof
\isakeywordONE{unfolding}\isamarkupfalse%
\ OclAllInstances{\isacharunderscore}{\kern0pt}at{\isacharunderscore}{\kern0pt}post{\isacharunderscore}{\kern0pt}def\ post\isactrlsub s\isactrlsub t\isactrlsub a\isactrlsub t\isactrlsub e{\isacharunderscore}{\kern0pt}def%
\endisatagproof
\isanewline}%
\SNIP{lemma:OclAllInstances-at-postBrakePad-exec-4}{%
\isatagproof
\ \ \isakeywordONE{by}\isamarkupfalse%
{\isacharparenleft}{\kern0pt}rule\ OclAllInstances{\isacharunderscore}{\kern0pt}generic\isactrlsub B\isactrlsub r\isactrlsub a\isactrlsub k\isactrlsub e\isactrlsub P\isactrlsub a\isactrlsub d{\isacharunderscore}{\kern0pt}exec{\isacharparenright}{\kern0pt}\endisatagproof
\isadelimproof
\endisadelimproof
}%
\SNIP{lemma:OclAllInstances-at-postCAD-Model-exec-0}{%
\setisabellecontext{Brake{\isacharunderscore}{\kern0pt}System}%
\isakeywordONE{lemma}\isamarkupfalse%
\ OclAllInstances{\isacharunderscore}{\kern0pt}at{\isacharunderscore}{\kern0pt}post\isactrlsub C\isactrlsub A\isactrlsub D\isactrlsub {\isacharunderscore}{\kern0pt}\isactrlsub M\isactrlsub o\isactrlsub d\isactrlsub e\isactrlsub l{\isacharunderscore}{\kern0pt}exec{\isacharcolon}{\kern0pt}\isanewline}%
\SNIP{lemma:OclAllInstances-at-postCAD-Model-exec-1}{%
\ \ {\isachardoublequoteopen}CAD{\isacharunderscore}{\kern0pt}Model\ {\isachardot}{\kern0pt}allInstances{\isacharparenleft}{\kern0pt}{\isacharparenright}{\kern0pt}\ {\isacharequal}{\kern0pt}\isanewline}%
\SNIP{lemma:OclAllInstances-at-postCAD-Model-exec-2}{%
\ \ \ \ \ \ \ \ {\isacharparenleft}{\kern0pt}{\isasymlambda}\ {\isasymtau}\ {\isacharcolon}{\kern0pt}{\isacharcolon}{\kern0pt}\ {\isasymAA}\ st{\isachardot}{\kern0pt}\ Abs{\isacharunderscore}{\kern0pt}Set\isactrlsub b\isactrlsub a\isactrlsub s\isactrlsub e\ {\isasymlfloor}{\isasymlfloor}Some\ {\isacharbackquote}{\kern0pt}\ CAD{\isacharunderscore}{\kern0pt}Model\ {\isacharbackquote}{\kern0pt}\ ran\ {\isacharparenleft}{\kern0pt}heap\ {\isacharparenleft}{\kern0pt}post\isactrlsub s\isactrlsub t\isactrlsub a\isactrlsub t\isactrlsub e\ {\isasymtau}{\isacharparenright}{\kern0pt}{\isacharparenright}{\kern0pt}{\isasymrfloor}{\isasymrfloor}{\isacharparenright}{\kern0pt}{\isachardoublequoteclose}\isadelimproof
\endisadelimproof
\isanewline}%
\SNIP{lemma:OclAllInstances-at-postCAD-Model-exec-3}{%
\isadelimproof
\ \ \endisadelimproof
\isatagproof
\isakeywordONE{unfolding}\isamarkupfalse%
\ OclAllInstances{\isacharunderscore}{\kern0pt}at{\isacharunderscore}{\kern0pt}post{\isacharunderscore}{\kern0pt}def\ post\isactrlsub s\isactrlsub t\isactrlsub a\isactrlsub t\isactrlsub e{\isacharunderscore}{\kern0pt}def%
\endisatagproof
\isanewline}%
\SNIP{lemma:OclAllInstances-at-postCAD-Model-exec-4}{%
\isatagproof
\ \ \isakeywordONE{by}\isamarkupfalse%
{\isacharparenleft}{\kern0pt}rule\ OclAllInstances{\isacharunderscore}{\kern0pt}generic\isactrlsub C\isactrlsub A\isactrlsub D\isactrlsub {\isacharunderscore}{\kern0pt}\isactrlsub M\isactrlsub o\isactrlsub d\isactrlsub e\isactrlsub l{\isacharunderscore}{\kern0pt}exec{\isacharparenright}{\kern0pt}\endisatagproof
\isadelimproof
\endisadelimproof
}%
\SNIP{lemma:OclAllInstances-at-postNamespace-exec-0}{%
\setisabellecontext{Brake{\isacharunderscore}{\kern0pt}System}%
\isakeywordONE{lemma}\isamarkupfalse%
\ OclAllInstances{\isacharunderscore}{\kern0pt}at{\isacharunderscore}{\kern0pt}post\isactrlsub N\isactrlsub a\isactrlsub m\isactrlsub e\isactrlsub s\isactrlsub p\isactrlsub a\isactrlsub c\isactrlsub e{\isacharunderscore}{\kern0pt}exec{\isacharcolon}{\kern0pt}\isanewline}%
\SNIP{lemma:OclAllInstances-at-postNamespace-exec-1}{%
\ \ {\isachardoublequoteopen}Namespace\ {\isachardot}{\kern0pt}allInstances{\isacharparenleft}{\kern0pt}{\isacharparenright}{\kern0pt}\ {\isacharequal}{\kern0pt}\isanewline}%
\SNIP{lemma:OclAllInstances-at-postNamespace-exec-2}{%
\ \ \ \ \ \ \ \ {\isacharparenleft}{\kern0pt}{\isasymlambda}\ {\isasymtau}\ {\isacharcolon}{\kern0pt}{\isacharcolon}{\kern0pt}\ {\isasymAA}\ st{\isachardot}{\kern0pt}\ Abs{\isacharunderscore}{\kern0pt}Set\isactrlsub b\isactrlsub a\isactrlsub s\isactrlsub e\ {\isasymlfloor}{\isasymlfloor}Some\ {\isacharbackquote}{\kern0pt}\ Namespace\ {\isacharbackquote}{\kern0pt}\ ran\ {\isacharparenleft}{\kern0pt}heap\ {\isacharparenleft}{\kern0pt}post\isactrlsub s\isactrlsub t\isactrlsub a\isactrlsub t\isactrlsub e\ {\isasymtau}{\isacharparenright}{\kern0pt}{\isacharparenright}{\kern0pt}{\isasymrfloor}{\isasymrfloor}{\isacharparenright}{\kern0pt}{\isachardoublequoteclose}\isadelimproof
\endisadelimproof
\isanewline}%
\SNIP{lemma:OclAllInstances-at-postNamespace-exec-3}{%
\isadelimproof
\ \ \endisadelimproof
\isatagproof
\isakeywordONE{unfolding}\isamarkupfalse%
\ OclAllInstances{\isacharunderscore}{\kern0pt}at{\isacharunderscore}{\kern0pt}post{\isacharunderscore}{\kern0pt}def\ post\isactrlsub s\isactrlsub t\isactrlsub a\isactrlsub t\isactrlsub e{\isacharunderscore}{\kern0pt}def%
\endisatagproof
\isanewline}%
\SNIP{lemma:OclAllInstances-at-postNamespace-exec-4}{%
\isatagproof
\ \ \isakeywordONE{by}\isamarkupfalse%
{\isacharparenleft}{\kern0pt}rule\ OclAllInstances{\isacharunderscore}{\kern0pt}generic\isactrlsub N\isactrlsub a\isactrlsub m\isactrlsub e\isactrlsub s\isactrlsub p\isactrlsub a\isactrlsub c\isactrlsub e{\isacharunderscore}{\kern0pt}exec{\isacharparenright}{\kern0pt}\endisatagproof
\isadelimproof
\endisadelimproof
}%
\SNIP{lemma:OclAllInstances-at-postParameter-exec-0}{%
\setisabellecontext{Brake{\isacharunderscore}{\kern0pt}System}%
\isakeywordONE{lemma}\isamarkupfalse%
\ OclAllInstances{\isacharunderscore}{\kern0pt}at{\isacharunderscore}{\kern0pt}post\isactrlsub P\isactrlsub a\isactrlsub r\isactrlsub a\isactrlsub m\isactrlsub e\isactrlsub t\isactrlsub e\isactrlsub r{\isacharunderscore}{\kern0pt}exec{\isacharcolon}{\kern0pt}\isanewline}%
\SNIP{lemma:OclAllInstances-at-postParameter-exec-1}{%
\ \ {\isachardoublequoteopen}Parameter\ {\isachardot}{\kern0pt}allInstances{\isacharparenleft}{\kern0pt}{\isacharparenright}{\kern0pt}\ {\isacharequal}{\kern0pt}\isanewline}%
\SNIP{lemma:OclAllInstances-at-postParameter-exec-2}{%
\ \ \ \ \ \ \ \ {\isacharparenleft}{\kern0pt}{\isasymlambda}\ {\isasymtau}\ {\isacharcolon}{\kern0pt}{\isacharcolon}{\kern0pt}\ {\isasymAA}\ st{\isachardot}{\kern0pt}\ Abs{\isacharunderscore}{\kern0pt}Set\isactrlsub b\isactrlsub a\isactrlsub s\isactrlsub e\ {\isasymlfloor}{\isasymlfloor}Some\ {\isacharbackquote}{\kern0pt}\ Parameter\ {\isacharbackquote}{\kern0pt}\ ran\ {\isacharparenleft}{\kern0pt}heap\ {\isacharparenleft}{\kern0pt}post\isactrlsub s\isactrlsub t\isactrlsub a\isactrlsub t\isactrlsub e\ {\isasymtau}{\isacharparenright}{\kern0pt}{\isacharparenright}{\kern0pt}{\isasymrfloor}{\isasymrfloor}{\isacharparenright}{\kern0pt}{\isachardoublequoteclose}\isadelimproof
\endisadelimproof
\isanewline}%
\SNIP{lemma:OclAllInstances-at-postParameter-exec-3}{%
\isadelimproof
\ \ \endisadelimproof
\isatagproof
\isakeywordONE{unfolding}\isamarkupfalse%
\ OclAllInstances{\isacharunderscore}{\kern0pt}at{\isacharunderscore}{\kern0pt}post{\isacharunderscore}{\kern0pt}def\ post\isactrlsub s\isactrlsub t\isactrlsub a\isactrlsub t\isactrlsub e{\isacharunderscore}{\kern0pt}def%
\endisatagproof
\isanewline}%
\SNIP{lemma:OclAllInstances-at-postParameter-exec-4}{%
\isatagproof
\ \ \isakeywordONE{by}\isamarkupfalse%
{\isacharparenleft}{\kern0pt}rule\ OclAllInstances{\isacharunderscore}{\kern0pt}generic\isactrlsub P\isactrlsub a\isactrlsub r\isactrlsub a\isactrlsub m\isactrlsub e\isactrlsub t\isactrlsub e\isactrlsub r{\isacharunderscore}{\kern0pt}exec{\isacharparenright}{\kern0pt}\endisatagproof
\isadelimproof
\endisadelimproof
}%
\SNIP{lemma:OclAllInstances-at-postNumericParameter-exec-0}{%
\setisabellecontext{Brake{\isacharunderscore}{\kern0pt}System}%
\isakeywordONE{lemma}\isamarkupfalse%
\ OclAllInstances{\isacharunderscore}{\kern0pt}at{\isacharunderscore}{\kern0pt}post\isactrlsub N\isactrlsub u\isactrlsub m\isactrlsub e\isactrlsub r\isactrlsub i\isactrlsub c\isactrlsub P\isactrlsub a\isactrlsub r\isactrlsub a\isactrlsub m\isactrlsub e\isactrlsub t\isactrlsub e\isactrlsub r{\isacharunderscore}{\kern0pt}exec{\isacharcolon}{\kern0pt}\isanewline}%
\SNIP{lemma:OclAllInstances-at-postNumericParameter-exec-1}{%
\ \ {\isachardoublequoteopen}NumericParameter\ {\isachardot}{\kern0pt}allInstances{\isacharparenleft}{\kern0pt}{\isacharparenright}{\kern0pt}\ {\isacharequal}{\kern0pt}\isanewline}%
\SNIP{lemma:OclAllInstances-at-postNumericParameter-exec-2}{%
\ \ \ \ \ \ \ \ {\isacharparenleft}{\kern0pt}{\isasymlambda}\ {\isasymtau}\ {\isacharcolon}{\kern0pt}{\isacharcolon}{\kern0pt}\ {\isasymAA}\ st{\isachardot}{\kern0pt}\isanewline}%
\SNIP{lemma:OclAllInstances-at-postNumericParameter-exec-3}{%
\ \ \ \ \ \ \ \ \ \ Abs{\isacharunderscore}{\kern0pt}Set\isactrlsub b\isactrlsub a\isactrlsub s\isactrlsub e\ {\isasymlfloor}{\isasymlfloor}Some\ {\isacharbackquote}{\kern0pt}\ NumericParameter\ {\isacharbackquote}{\kern0pt}\ ran\ {\isacharparenleft}{\kern0pt}heap\ {\isacharparenleft}{\kern0pt}post\isactrlsub s\isactrlsub t\isactrlsub a\isactrlsub t\isactrlsub e\ {\isasymtau}{\isacharparenright}{\kern0pt}{\isacharparenright}{\kern0pt}{\isasymrfloor}{\isasymrfloor}{\isacharparenright}{\kern0pt}{\isachardoublequoteclose}\isadelimproof
\endisadelimproof
\isanewline}%
\SNIP{lemma:OclAllInstances-at-postNumericParameter-exec-4}{%
\isadelimproof
\ \ \endisadelimproof
\isatagproof
\isakeywordONE{unfolding}\isamarkupfalse%
\ OclAllInstances{\isacharunderscore}{\kern0pt}at{\isacharunderscore}{\kern0pt}post{\isacharunderscore}{\kern0pt}def\ post\isactrlsub s\isactrlsub t\isactrlsub a\isactrlsub t\isactrlsub e{\isacharunderscore}{\kern0pt}def%
\endisatagproof
\isanewline}%
\SNIP{lemma:OclAllInstances-at-postNumericParameter-exec-5}{%
\isatagproof
\ \ \isakeywordONE{by}\isamarkupfalse%
{\isacharparenleft}{\kern0pt}rule\ OclAllInstances{\isacharunderscore}{\kern0pt}generic\isactrlsub N\isactrlsub u\isactrlsub m\isactrlsub e\isactrlsub r\isactrlsub i\isactrlsub c\isactrlsub P\isactrlsub a\isactrlsub r\isactrlsub a\isactrlsub m\isactrlsub e\isactrlsub t\isactrlsub e\isactrlsub r{\isacharunderscore}{\kern0pt}exec{\isacharparenright}{\kern0pt}\endisatagproof
\isadelimproof
\endisadelimproof
}%
\SNIP{lemma:OclAllInstances-at-postStringParameter-exec-0}{%
\setisabellecontext{Brake{\isacharunderscore}{\kern0pt}System}%
\isakeywordONE{lemma}\isamarkupfalse%
\ OclAllInstances{\isacharunderscore}{\kern0pt}at{\isacharunderscore}{\kern0pt}post\isactrlsub S\isactrlsub t\isactrlsub r\isactrlsub i\isactrlsub n\isactrlsub g\isactrlsub P\isactrlsub a\isactrlsub r\isactrlsub a\isactrlsub m\isactrlsub e\isactrlsub t\isactrlsub e\isactrlsub r{\isacharunderscore}{\kern0pt}exec{\isacharcolon}{\kern0pt}\isanewline}%
\SNIP{lemma:OclAllInstances-at-postStringParameter-exec-1}{%
\ \ {\isachardoublequoteopen}StringParameter\ {\isachardot}{\kern0pt}allInstances{\isacharparenleft}{\kern0pt}{\isacharparenright}{\kern0pt}\ {\isacharequal}{\kern0pt}\isanewline}%
\SNIP{lemma:OclAllInstances-at-postStringParameter-exec-2}{%
\ \ \ \ \ \ \ \ {\isacharparenleft}{\kern0pt}{\isasymlambda}\ {\isasymtau}\ {\isacharcolon}{\kern0pt}{\isacharcolon}{\kern0pt}\ {\isasymAA}\ st{\isachardot}{\kern0pt}\isanewline}%
\SNIP{lemma:OclAllInstances-at-postStringParameter-exec-3}{%
\ \ \ \ \ \ \ \ \ \ Abs{\isacharunderscore}{\kern0pt}Set\isactrlsub b\isactrlsub a\isactrlsub s\isactrlsub e\ {\isasymlfloor}{\isasymlfloor}Some\ {\isacharbackquote}{\kern0pt}\ StringParameter\ {\isacharbackquote}{\kern0pt}\ ran\ {\isacharparenleft}{\kern0pt}heap\ {\isacharparenleft}{\kern0pt}post\isactrlsub s\isactrlsub t\isactrlsub a\isactrlsub t\isactrlsub e\ {\isasymtau}{\isacharparenright}{\kern0pt}{\isacharparenright}{\kern0pt}{\isasymrfloor}{\isasymrfloor}{\isacharparenright}{\kern0pt}{\isachardoublequoteclose}\isadelimproof
\endisadelimproof
\isanewline}%
\SNIP{lemma:OclAllInstances-at-postStringParameter-exec-4}{%
\isadelimproof
\ \ \endisadelimproof
\isatagproof
\isakeywordONE{unfolding}\isamarkupfalse%
\ OclAllInstances{\isacharunderscore}{\kern0pt}at{\isacharunderscore}{\kern0pt}post{\isacharunderscore}{\kern0pt}def\ post\isactrlsub s\isactrlsub t\isactrlsub a\isactrlsub t\isactrlsub e{\isacharunderscore}{\kern0pt}def%
\endisatagproof
\isanewline}%
\SNIP{lemma:OclAllInstances-at-postStringParameter-exec-5}{%
\isatagproof
\ \ \isakeywordONE{by}\isamarkupfalse%
{\isacharparenleft}{\kern0pt}rule\ OclAllInstances{\isacharunderscore}{\kern0pt}generic\isactrlsub S\isactrlsub t\isactrlsub r\isactrlsub i\isactrlsub n\isactrlsub g\isactrlsub P\isactrlsub a\isactrlsub r\isactrlsub a\isactrlsub m\isactrlsub e\isactrlsub t\isactrlsub e\isactrlsub r{\isacharunderscore}{\kern0pt}exec{\isacharparenright}{\kern0pt}\endisatagproof
\isadelimproof
\endisadelimproof
}%
\SNIP{lemma:OclAllInstances-at-postBooleanParameter-exec-0}{%
\setisabellecontext{Brake{\isacharunderscore}{\kern0pt}System}%
\isakeywordONE{lemma}\isamarkupfalse%
\ OclAllInstances{\isacharunderscore}{\kern0pt}at{\isacharunderscore}{\kern0pt}post\isactrlsub B\isactrlsub o\isactrlsub o\isactrlsub l\isactrlsub e\isactrlsub a\isactrlsub n\isactrlsub P\isactrlsub a\isactrlsub r\isactrlsub a\isactrlsub m\isactrlsub e\isactrlsub t\isactrlsub e\isactrlsub r{\isacharunderscore}{\kern0pt}exec{\isacharcolon}{\kern0pt}\isanewline}%
\SNIP{lemma:OclAllInstances-at-postBooleanParameter-exec-1}{%
\ \ {\isachardoublequoteopen}BooleanParameter\ {\isachardot}{\kern0pt}allInstances{\isacharparenleft}{\kern0pt}{\isacharparenright}{\kern0pt}\ {\isacharequal}{\kern0pt}\isanewline}%
\SNIP{lemma:OclAllInstances-at-postBooleanParameter-exec-2}{%
\ \ \ \ \ \ \ \ {\isacharparenleft}{\kern0pt}{\isasymlambda}\ {\isasymtau}\ {\isacharcolon}{\kern0pt}{\isacharcolon}{\kern0pt}\ {\isasymAA}\ st{\isachardot}{\kern0pt}\isanewline}%
\SNIP{lemma:OclAllInstances-at-postBooleanParameter-exec-3}{%
\ \ \ \ \ \ \ \ \ \ Abs{\isacharunderscore}{\kern0pt}Set\isactrlsub b\isactrlsub a\isactrlsub s\isactrlsub e\ {\isasymlfloor}{\isasymlfloor}Some\ {\isacharbackquote}{\kern0pt}\ BooleanParameter\ {\isacharbackquote}{\kern0pt}\ ran\ {\isacharparenleft}{\kern0pt}heap\ {\isacharparenleft}{\kern0pt}post\isactrlsub s\isactrlsub t\isactrlsub a\isactrlsub t\isactrlsub e\ {\isasymtau}{\isacharparenright}{\kern0pt}{\isacharparenright}{\kern0pt}{\isasymrfloor}{\isasymrfloor}{\isacharparenright}{\kern0pt}{\isachardoublequoteclose}\isadelimproof
\endisadelimproof
\isanewline}%
\SNIP{lemma:OclAllInstances-at-postBooleanParameter-exec-4}{%
\isadelimproof
\ \ \endisadelimproof
\isatagproof
\isakeywordONE{unfolding}\isamarkupfalse%
\ OclAllInstances{\isacharunderscore}{\kern0pt}at{\isacharunderscore}{\kern0pt}post{\isacharunderscore}{\kern0pt}def\ post\isactrlsub s\isactrlsub t\isactrlsub a\isactrlsub t\isactrlsub e{\isacharunderscore}{\kern0pt}def%
\endisatagproof
\isanewline}%
\SNIP{lemma:OclAllInstances-at-postBooleanParameter-exec-5}{%
\isatagproof
\ \ \isakeywordONE{by}\isamarkupfalse%
{\isacharparenleft}{\kern0pt}rule\ OclAllInstances{\isacharunderscore}{\kern0pt}generic\isactrlsub B\isactrlsub o\isactrlsub o\isactrlsub l\isactrlsub e\isactrlsub a\isactrlsub n\isactrlsub P\isactrlsub a\isactrlsub r\isactrlsub a\isactrlsub m\isactrlsub e\isactrlsub t\isactrlsub e\isactrlsub r{\isacharunderscore}{\kern0pt}exec{\isacharparenright}{\kern0pt}\endisatagproof
\isadelimproof
\endisadelimproof
}%
\SNIP{lemma:OclAllInstances-at-preBrakeSystem-exec-0}{%
\setisabellecontext{Brake{\isacharunderscore}{\kern0pt}System}%
\isakeywordONE{lemma}\isamarkupfalse%
\ OclAllInstances{\isacharunderscore}{\kern0pt}at{\isacharunderscore}{\kern0pt}pre\isactrlsub B\isactrlsub r\isactrlsub a\isactrlsub k\isactrlsub e\isactrlsub S\isactrlsub y\isactrlsub s\isactrlsub t\isactrlsub e\isactrlsub m{\isacharunderscore}{\kern0pt}exec{\isacharcolon}{\kern0pt}\isanewline}%
\SNIP{lemma:OclAllInstances-at-preBrakeSystem-exec-1}{%
\ \ {\isachardoublequoteopen}BrakeSystem\ {\isachardot}{\kern0pt}allInstances{\isacharat}{\kern0pt}pre{\isacharparenleft}{\kern0pt}{\isacharparenright}{\kern0pt}\ {\isacharequal}{\kern0pt}\isanewline}%
\SNIP{lemma:OclAllInstances-at-preBrakeSystem-exec-2}{%
\ \ \ \ \ \ \ \ {\isacharparenleft}{\kern0pt}{\isasymlambda}\ {\isasymtau}\ {\isacharcolon}{\kern0pt}{\isacharcolon}{\kern0pt}\ {\isasymAA}\ st{\isachardot}{\kern0pt}\ Abs{\isacharunderscore}{\kern0pt}Set\isactrlsub b\isactrlsub a\isactrlsub s\isactrlsub e\ {\isasymlfloor}{\isasymlfloor}Some\ {\isacharbackquote}{\kern0pt}\ BrakeSystem\ {\isacharbackquote}{\kern0pt}\ ran\ {\isacharparenleft}{\kern0pt}heap\ {\isacharparenleft}{\kern0pt}pre\isactrlsub s\isactrlsub t\isactrlsub a\isactrlsub t\isactrlsub e\ {\isasymtau}{\isacharparenright}{\kern0pt}{\isacharparenright}{\kern0pt}{\isasymrfloor}{\isasymrfloor}{\isacharparenright}{\kern0pt}{\isachardoublequoteclose}\isadelimproof
\endisadelimproof
\isanewline}%
\SNIP{lemma:OclAllInstances-at-preBrakeSystem-exec-3}{%
\isadelimproof
\ \ \endisadelimproof
\isatagproof
\isakeywordONE{unfolding}\isamarkupfalse%
\ OclAllInstances{\isacharunderscore}{\kern0pt}at{\isacharunderscore}{\kern0pt}pre{\isacharunderscore}{\kern0pt}def\ pre\isactrlsub s\isactrlsub t\isactrlsub a\isactrlsub t\isactrlsub e{\isacharunderscore}{\kern0pt}def%
\endisatagproof
\isanewline}%
\SNIP{lemma:OclAllInstances-at-preBrakeSystem-exec-4}{%
\isatagproof
\ \ \isakeywordONE{by}\isamarkupfalse%
{\isacharparenleft}{\kern0pt}rule\ OclAllInstances{\isacharunderscore}{\kern0pt}generic\isactrlsub B\isactrlsub r\isactrlsub a\isactrlsub k\isactrlsub e\isactrlsub S\isactrlsub y\isactrlsub s\isactrlsub t\isactrlsub e\isactrlsub m{\isacharunderscore}{\kern0pt}exec{\isacharparenright}{\kern0pt}\endisatagproof
\isadelimproof
\endisadelimproof
}%
\SNIP{lemma:OclAllInstances-at-preBrakeComponent-exec-0}{%
\setisabellecontext{Brake{\isacharunderscore}{\kern0pt}System}%
\isakeywordONE{lemma}\isamarkupfalse%
\ OclAllInstances{\isacharunderscore}{\kern0pt}at{\isacharunderscore}{\kern0pt}pre\isactrlsub B\isactrlsub r\isactrlsub a\isactrlsub k\isactrlsub e\isactrlsub C\isactrlsub o\isactrlsub m\isactrlsub p\isactrlsub o\isactrlsub n\isactrlsub e\isactrlsub n\isactrlsub t{\isacharunderscore}{\kern0pt}exec{\isacharcolon}{\kern0pt}\isanewline}%
\SNIP{lemma:OclAllInstances-at-preBrakeComponent-exec-1}{%
\ \ {\isachardoublequoteopen}BrakeComponent\ {\isachardot}{\kern0pt}allInstances{\isacharat}{\kern0pt}pre{\isacharparenleft}{\kern0pt}{\isacharparenright}{\kern0pt}\ {\isacharequal}{\kern0pt}\isanewline}%
\SNIP{lemma:OclAllInstances-at-preBrakeComponent-exec-2}{%
\ \ \ \ \ \ \ \ {\isacharparenleft}{\kern0pt}{\isasymlambda}\ {\isasymtau}\ {\isacharcolon}{\kern0pt}{\isacharcolon}{\kern0pt}\ {\isasymAA}\ st{\isachardot}{\kern0pt}\isanewline}%
\SNIP{lemma:OclAllInstances-at-preBrakeComponent-exec-3}{%
\ \ \ \ \ \ \ \ \ \ Abs{\isacharunderscore}{\kern0pt}Set\isactrlsub b\isactrlsub a\isactrlsub s\isactrlsub e\ {\isasymlfloor}{\isasymlfloor}Some\ {\isacharbackquote}{\kern0pt}\ BrakeComponent\ {\isacharbackquote}{\kern0pt}\ ran\ {\isacharparenleft}{\kern0pt}heap\ {\isacharparenleft}{\kern0pt}pre\isactrlsub s\isactrlsub t\isactrlsub a\isactrlsub t\isactrlsub e\ {\isasymtau}{\isacharparenright}{\kern0pt}{\isacharparenright}{\kern0pt}{\isasymrfloor}{\isasymrfloor}{\isacharparenright}{\kern0pt}{\isachardoublequoteclose}\isadelimproof
\endisadelimproof
\isanewline}%
\SNIP{lemma:OclAllInstances-at-preBrakeComponent-exec-4}{%
\isadelimproof
\ \ \endisadelimproof
\isatagproof
\isakeywordONE{unfolding}\isamarkupfalse%
\ OclAllInstances{\isacharunderscore}{\kern0pt}at{\isacharunderscore}{\kern0pt}pre{\isacharunderscore}{\kern0pt}def\ pre\isactrlsub s\isactrlsub t\isactrlsub a\isactrlsub t\isactrlsub e{\isacharunderscore}{\kern0pt}def%
\endisatagproof
\isanewline}%
\SNIP{lemma:OclAllInstances-at-preBrakeComponent-exec-5}{%
\isatagproof
\ \ \isakeywordONE{by}\isamarkupfalse%
{\isacharparenleft}{\kern0pt}rule\ OclAllInstances{\isacharunderscore}{\kern0pt}generic\isactrlsub B\isactrlsub r\isactrlsub a\isactrlsub k\isactrlsub e\isactrlsub C\isactrlsub o\isactrlsub m\isactrlsub p\isactrlsub o\isactrlsub n\isactrlsub e\isactrlsub n\isactrlsub t{\isacharunderscore}{\kern0pt}exec{\isacharparenright}{\kern0pt}\endisatagproof
\isadelimproof
\endisadelimproof
}%
\SNIP{lemma:OclAllInstances-at-preABSSensor-exec-0}{%
\setisabellecontext{Brake{\isacharunderscore}{\kern0pt}System}%
\isakeywordONE{lemma}\isamarkupfalse%
\ OclAllInstances{\isacharunderscore}{\kern0pt}at{\isacharunderscore}{\kern0pt}pre\isactrlsub A\isactrlsub B\isactrlsub S\isactrlsub S\isactrlsub e\isactrlsub n\isactrlsub s\isactrlsub o\isactrlsub r{\isacharunderscore}{\kern0pt}exec{\isacharcolon}{\kern0pt}\isanewline}%
\SNIP{lemma:OclAllInstances-at-preABSSensor-exec-1}{%
\ \ {\isachardoublequoteopen}ABSSensor\ {\isachardot}{\kern0pt}allInstances{\isacharat}{\kern0pt}pre{\isacharparenleft}{\kern0pt}{\isacharparenright}{\kern0pt}\ {\isacharequal}{\kern0pt}\isanewline}%
\SNIP{lemma:OclAllInstances-at-preABSSensor-exec-2}{%
\ \ \ \ \ \ \ \ {\isacharparenleft}{\kern0pt}{\isasymlambda}\ {\isasymtau}\ {\isacharcolon}{\kern0pt}{\isacharcolon}{\kern0pt}\ {\isasymAA}\ st{\isachardot}{\kern0pt}\ Abs{\isacharunderscore}{\kern0pt}Set\isactrlsub b\isactrlsub a\isactrlsub s\isactrlsub e\ {\isasymlfloor}{\isasymlfloor}Some\ {\isacharbackquote}{\kern0pt}\ ABSSensor\ {\isacharbackquote}{\kern0pt}\ ran\ {\isacharparenleft}{\kern0pt}heap\ {\isacharparenleft}{\kern0pt}pre\isactrlsub s\isactrlsub t\isactrlsub a\isactrlsub t\isactrlsub e\ {\isasymtau}{\isacharparenright}{\kern0pt}{\isacharparenright}{\kern0pt}{\isasymrfloor}{\isasymrfloor}{\isacharparenright}{\kern0pt}{\isachardoublequoteclose}\isadelimproof
\endisadelimproof
\isanewline}%
\SNIP{lemma:OclAllInstances-at-preABSSensor-exec-3}{%
\isadelimproof
\ \ \endisadelimproof
\isatagproof
\isakeywordONE{unfolding}\isamarkupfalse%
\ OclAllInstances{\isacharunderscore}{\kern0pt}at{\isacharunderscore}{\kern0pt}pre{\isacharunderscore}{\kern0pt}def\ pre\isactrlsub s\isactrlsub t\isactrlsub a\isactrlsub t\isactrlsub e{\isacharunderscore}{\kern0pt}def%
\endisatagproof
\isanewline}%
\SNIP{lemma:OclAllInstances-at-preABSSensor-exec-4}{%
\isatagproof
\ \ \isakeywordONE{by}\isamarkupfalse%
{\isacharparenleft}{\kern0pt}rule\ OclAllInstances{\isacharunderscore}{\kern0pt}generic\isactrlsub A\isactrlsub B\isactrlsub S\isactrlsub S\isactrlsub e\isactrlsub n\isactrlsub s\isactrlsub o\isactrlsub r{\isacharunderscore}{\kern0pt}exec{\isacharparenright}{\kern0pt}\endisatagproof
\isadelimproof
\endisadelimproof
}%
\SNIP{lemma:OclAllInstances-at-preBrakeCaliper-exec-0}{%
\setisabellecontext{Brake{\isacharunderscore}{\kern0pt}System}%
\isakeywordONE{lemma}\isamarkupfalse%
\ OclAllInstances{\isacharunderscore}{\kern0pt}at{\isacharunderscore}{\kern0pt}pre\isactrlsub B\isactrlsub r\isactrlsub a\isactrlsub k\isactrlsub e\isactrlsub C\isactrlsub a\isactrlsub l\isactrlsub i\isactrlsub p\isactrlsub e\isactrlsub r{\isacharunderscore}{\kern0pt}exec{\isacharcolon}{\kern0pt}\isanewline}%
\SNIP{lemma:OclAllInstances-at-preBrakeCaliper-exec-1}{%
\ \ {\isachardoublequoteopen}BrakeCaliper\ {\isachardot}{\kern0pt}allInstances{\isacharat}{\kern0pt}pre{\isacharparenleft}{\kern0pt}{\isacharparenright}{\kern0pt}\ {\isacharequal}{\kern0pt}\isanewline}%
\SNIP{lemma:OclAllInstances-at-preBrakeCaliper-exec-2}{%
\ \ \ \ \ \ \ \ {\isacharparenleft}{\kern0pt}{\isasymlambda}\ {\isasymtau}\ {\isacharcolon}{\kern0pt}{\isacharcolon}{\kern0pt}\ {\isasymAA}\ st{\isachardot}{\kern0pt}\ Abs{\isacharunderscore}{\kern0pt}Set\isactrlsub b\isactrlsub a\isactrlsub s\isactrlsub e\ {\isasymlfloor}{\isasymlfloor}Some\ {\isacharbackquote}{\kern0pt}\ BrakeCaliper\ {\isacharbackquote}{\kern0pt}\ ran\ {\isacharparenleft}{\kern0pt}heap\ {\isacharparenleft}{\kern0pt}pre\isactrlsub s\isactrlsub t\isactrlsub a\isactrlsub t\isactrlsub e\ {\isasymtau}{\isacharparenright}{\kern0pt}{\isacharparenright}{\kern0pt}{\isasymrfloor}{\isasymrfloor}{\isacharparenright}{\kern0pt}{\isachardoublequoteclose}\isadelimproof
\endisadelimproof
\isanewline}%
\SNIP{lemma:OclAllInstances-at-preBrakeCaliper-exec-3}{%
\isadelimproof
\ \ \endisadelimproof
\isatagproof
\isakeywordONE{unfolding}\isamarkupfalse%
\ OclAllInstances{\isacharunderscore}{\kern0pt}at{\isacharunderscore}{\kern0pt}pre{\isacharunderscore}{\kern0pt}def\ pre\isactrlsub s\isactrlsub t\isactrlsub a\isactrlsub t\isactrlsub e{\isacharunderscore}{\kern0pt}def%
\endisatagproof
\isanewline}%
\SNIP{lemma:OclAllInstances-at-preBrakeCaliper-exec-4}{%
\isatagproof
\ \ \isakeywordONE{by}\isamarkupfalse%
{\isacharparenleft}{\kern0pt}rule\ OclAllInstances{\isacharunderscore}{\kern0pt}generic\isactrlsub B\isactrlsub r\isactrlsub a\isactrlsub k\isactrlsub e\isactrlsub C\isactrlsub a\isactrlsub l\isactrlsub i\isactrlsub p\isactrlsub e\isactrlsub r{\isacharunderscore}{\kern0pt}exec{\isacharparenright}{\kern0pt}\endisatagproof
\isadelimproof
\endisadelimproof
}%
\SNIP{lemma:OclAllInstances-at-preBrakeHose-exec-0}{%
\setisabellecontext{Brake{\isacharunderscore}{\kern0pt}System}%
\isakeywordONE{lemma}\isamarkupfalse%
\ OclAllInstances{\isacharunderscore}{\kern0pt}at{\isacharunderscore}{\kern0pt}pre\isactrlsub B\isactrlsub r\isactrlsub a\isactrlsub k\isactrlsub e\isactrlsub H\isactrlsub o\isactrlsub s\isactrlsub e{\isacharunderscore}{\kern0pt}exec{\isacharcolon}{\kern0pt}\isanewline}%
\SNIP{lemma:OclAllInstances-at-preBrakeHose-exec-1}{%
\ \ {\isachardoublequoteopen}BrakeHose\ {\isachardot}{\kern0pt}allInstances{\isacharat}{\kern0pt}pre{\isacharparenleft}{\kern0pt}{\isacharparenright}{\kern0pt}\ {\isacharequal}{\kern0pt}\isanewline}%
\SNIP{lemma:OclAllInstances-at-preBrakeHose-exec-2}{%
\ \ \ \ \ \ \ \ {\isacharparenleft}{\kern0pt}{\isasymlambda}\ {\isasymtau}\ {\isacharcolon}{\kern0pt}{\isacharcolon}{\kern0pt}\ {\isasymAA}\ st{\isachardot}{\kern0pt}\ Abs{\isacharunderscore}{\kern0pt}Set\isactrlsub b\isactrlsub a\isactrlsub s\isactrlsub e\ {\isasymlfloor}{\isasymlfloor}Some\ {\isacharbackquote}{\kern0pt}\ BrakeHose\ {\isacharbackquote}{\kern0pt}\ ran\ {\isacharparenleft}{\kern0pt}heap\ {\isacharparenleft}{\kern0pt}pre\isactrlsub s\isactrlsub t\isactrlsub a\isactrlsub t\isactrlsub e\ {\isasymtau}{\isacharparenright}{\kern0pt}{\isacharparenright}{\kern0pt}{\isasymrfloor}{\isasymrfloor}{\isacharparenright}{\kern0pt}{\isachardoublequoteclose}\isadelimproof
\endisadelimproof
\isanewline}%
\SNIP{lemma:OclAllInstances-at-preBrakeHose-exec-3}{%
\isadelimproof
\ \ \endisadelimproof
\isatagproof
\isakeywordONE{unfolding}\isamarkupfalse%
\ OclAllInstances{\isacharunderscore}{\kern0pt}at{\isacharunderscore}{\kern0pt}pre{\isacharunderscore}{\kern0pt}def\ pre\isactrlsub s\isactrlsub t\isactrlsub a\isactrlsub t\isactrlsub e{\isacharunderscore}{\kern0pt}def%
\endisatagproof
\isanewline}%
\SNIP{lemma:OclAllInstances-at-preBrakeHose-exec-4}{%
\isatagproof
\ \ \isakeywordONE{by}\isamarkupfalse%
{\isacharparenleft}{\kern0pt}rule\ OclAllInstances{\isacharunderscore}{\kern0pt}generic\isactrlsub B\isactrlsub r\isactrlsub a\isactrlsub k\isactrlsub e\isactrlsub H\isactrlsub o\isactrlsub s\isactrlsub e{\isacharunderscore}{\kern0pt}exec{\isacharparenright}{\kern0pt}\endisatagproof
\isadelimproof
\endisadelimproof
}%
\SNIP{lemma:OclAllInstances-at-preBrakeDisk-exec-0}{%
\setisabellecontext{Brake{\isacharunderscore}{\kern0pt}System}%
\isakeywordONE{lemma}\isamarkupfalse%
\ OclAllInstances{\isacharunderscore}{\kern0pt}at{\isacharunderscore}{\kern0pt}pre\isactrlsub B\isactrlsub r\isactrlsub a\isactrlsub k\isactrlsub e\isactrlsub D\isactrlsub i\isactrlsub s\isactrlsub k{\isacharunderscore}{\kern0pt}exec{\isacharcolon}{\kern0pt}\isanewline}%
\SNIP{lemma:OclAllInstances-at-preBrakeDisk-exec-1}{%
\ \ {\isachardoublequoteopen}BrakeDisk\ {\isachardot}{\kern0pt}allInstances{\isacharat}{\kern0pt}pre{\isacharparenleft}{\kern0pt}{\isacharparenright}{\kern0pt}\ {\isacharequal}{\kern0pt}\isanewline}%
\SNIP{lemma:OclAllInstances-at-preBrakeDisk-exec-2}{%
\ \ \ \ \ \ \ \ {\isacharparenleft}{\kern0pt}{\isasymlambda}\ {\isasymtau}\ {\isacharcolon}{\kern0pt}{\isacharcolon}{\kern0pt}\ {\isasymAA}\ st{\isachardot}{\kern0pt}\ Abs{\isacharunderscore}{\kern0pt}Set\isactrlsub b\isactrlsub a\isactrlsub s\isactrlsub e\ {\isasymlfloor}{\isasymlfloor}Some\ {\isacharbackquote}{\kern0pt}\ BrakeDisk\ {\isacharbackquote}{\kern0pt}\ ran\ {\isacharparenleft}{\kern0pt}heap\ {\isacharparenleft}{\kern0pt}pre\isactrlsub s\isactrlsub t\isactrlsub a\isactrlsub t\isactrlsub e\ {\isasymtau}{\isacharparenright}{\kern0pt}{\isacharparenright}{\kern0pt}{\isasymrfloor}{\isasymrfloor}{\isacharparenright}{\kern0pt}{\isachardoublequoteclose}\isadelimproof
\endisadelimproof
\isanewline}%
\SNIP{lemma:OclAllInstances-at-preBrakeDisk-exec-3}{%
\isadelimproof
\ \ \endisadelimproof
\isatagproof
\isakeywordONE{unfolding}\isamarkupfalse%
\ OclAllInstances{\isacharunderscore}{\kern0pt}at{\isacharunderscore}{\kern0pt}pre{\isacharunderscore}{\kern0pt}def\ pre\isactrlsub s\isactrlsub t\isactrlsub a\isactrlsub t\isactrlsub e{\isacharunderscore}{\kern0pt}def%
\endisatagproof
\isanewline}%
\SNIP{lemma:OclAllInstances-at-preBrakeDisk-exec-4}{%
\isatagproof
\ \ \isakeywordONE{by}\isamarkupfalse%
{\isacharparenleft}{\kern0pt}rule\ OclAllInstances{\isacharunderscore}{\kern0pt}generic\isactrlsub B\isactrlsub r\isactrlsub a\isactrlsub k\isactrlsub e\isactrlsub D\isactrlsub i\isactrlsub s\isactrlsub k{\isacharunderscore}{\kern0pt}exec{\isacharparenright}{\kern0pt}\endisatagproof
\isadelimproof
\endisadelimproof
}%
\SNIP{lemma:OclAllInstances-at-preBrakePad-exec-0}{%
\setisabellecontext{Brake{\isacharunderscore}{\kern0pt}System}%
\isakeywordONE{lemma}\isamarkupfalse%
\ OclAllInstances{\isacharunderscore}{\kern0pt}at{\isacharunderscore}{\kern0pt}pre\isactrlsub B\isactrlsub r\isactrlsub a\isactrlsub k\isactrlsub e\isactrlsub P\isactrlsub a\isactrlsub d{\isacharunderscore}{\kern0pt}exec{\isacharcolon}{\kern0pt}\isanewline}%
\SNIP{lemma:OclAllInstances-at-preBrakePad-exec-1}{%
\ \ {\isachardoublequoteopen}BrakePad\ {\isachardot}{\kern0pt}allInstances{\isacharat}{\kern0pt}pre{\isacharparenleft}{\kern0pt}{\isacharparenright}{\kern0pt}\ {\isacharequal}{\kern0pt}\isanewline}%
\SNIP{lemma:OclAllInstances-at-preBrakePad-exec-2}{%
\ \ \ \ \ \ \ \ {\isacharparenleft}{\kern0pt}{\isasymlambda}\ {\isasymtau}\ {\isacharcolon}{\kern0pt}{\isacharcolon}{\kern0pt}\ {\isasymAA}\ st{\isachardot}{\kern0pt}\ Abs{\isacharunderscore}{\kern0pt}Set\isactrlsub b\isactrlsub a\isactrlsub s\isactrlsub e\ {\isasymlfloor}{\isasymlfloor}Some\ {\isacharbackquote}{\kern0pt}\ BrakePad\ {\isacharbackquote}{\kern0pt}\ ran\ {\isacharparenleft}{\kern0pt}heap\ {\isacharparenleft}{\kern0pt}pre\isactrlsub s\isactrlsub t\isactrlsub a\isactrlsub t\isactrlsub e\ {\isasymtau}{\isacharparenright}{\kern0pt}{\isacharparenright}{\kern0pt}{\isasymrfloor}{\isasymrfloor}{\isacharparenright}{\kern0pt}{\isachardoublequoteclose}\isadelimproof
\endisadelimproof
\isanewline}%
\SNIP{lemma:OclAllInstances-at-preBrakePad-exec-3}{%
\isadelimproof
\ \ \endisadelimproof
\isatagproof
\isakeywordONE{unfolding}\isamarkupfalse%
\ OclAllInstances{\isacharunderscore}{\kern0pt}at{\isacharunderscore}{\kern0pt}pre{\isacharunderscore}{\kern0pt}def\ pre\isactrlsub s\isactrlsub t\isactrlsub a\isactrlsub t\isactrlsub e{\isacharunderscore}{\kern0pt}def%
\endisatagproof
\isanewline}%
\SNIP{lemma:OclAllInstances-at-preBrakePad-exec-4}{%
\isatagproof
\ \ \isakeywordONE{by}\isamarkupfalse%
{\isacharparenleft}{\kern0pt}rule\ OclAllInstances{\isacharunderscore}{\kern0pt}generic\isactrlsub B\isactrlsub r\isactrlsub a\isactrlsub k\isactrlsub e\isactrlsub P\isactrlsub a\isactrlsub d{\isacharunderscore}{\kern0pt}exec{\isacharparenright}{\kern0pt}\endisatagproof
\isadelimproof
\endisadelimproof
}%
\SNIP{lemma:OclAllInstances-at-preCAD-Model-exec-0}{%
\setisabellecontext{Brake{\isacharunderscore}{\kern0pt}System}%
\isakeywordONE{lemma}\isamarkupfalse%
\ OclAllInstances{\isacharunderscore}{\kern0pt}at{\isacharunderscore}{\kern0pt}pre\isactrlsub C\isactrlsub A\isactrlsub D\isactrlsub {\isacharunderscore}{\kern0pt}\isactrlsub M\isactrlsub o\isactrlsub d\isactrlsub e\isactrlsub l{\isacharunderscore}{\kern0pt}exec{\isacharcolon}{\kern0pt}\isanewline}%
\SNIP{lemma:OclAllInstances-at-preCAD-Model-exec-1}{%
\ \ {\isachardoublequoteopen}CAD{\isacharunderscore}{\kern0pt}Model\ {\isachardot}{\kern0pt}allInstances{\isacharat}{\kern0pt}pre{\isacharparenleft}{\kern0pt}{\isacharparenright}{\kern0pt}\ {\isacharequal}{\kern0pt}\isanewline}%
\SNIP{lemma:OclAllInstances-at-preCAD-Model-exec-2}{%
\ \ \ \ \ \ \ \ {\isacharparenleft}{\kern0pt}{\isasymlambda}\ {\isasymtau}\ {\isacharcolon}{\kern0pt}{\isacharcolon}{\kern0pt}\ {\isasymAA}\ st{\isachardot}{\kern0pt}\ Abs{\isacharunderscore}{\kern0pt}Set\isactrlsub b\isactrlsub a\isactrlsub s\isactrlsub e\ {\isasymlfloor}{\isasymlfloor}Some\ {\isacharbackquote}{\kern0pt}\ CAD{\isacharunderscore}{\kern0pt}Model\ {\isacharbackquote}{\kern0pt}\ ran\ {\isacharparenleft}{\kern0pt}heap\ {\isacharparenleft}{\kern0pt}pre\isactrlsub s\isactrlsub t\isactrlsub a\isactrlsub t\isactrlsub e\ {\isasymtau}{\isacharparenright}{\kern0pt}{\isacharparenright}{\kern0pt}{\isasymrfloor}{\isasymrfloor}{\isacharparenright}{\kern0pt}{\isachardoublequoteclose}\isadelimproof
\endisadelimproof
\isanewline}%
\SNIP{lemma:OclAllInstances-at-preCAD-Model-exec-3}{%
\isadelimproof
\ \ \endisadelimproof
\isatagproof
\isakeywordONE{unfolding}\isamarkupfalse%
\ OclAllInstances{\isacharunderscore}{\kern0pt}at{\isacharunderscore}{\kern0pt}pre{\isacharunderscore}{\kern0pt}def\ pre\isactrlsub s\isactrlsub t\isactrlsub a\isactrlsub t\isactrlsub e{\isacharunderscore}{\kern0pt}def%
\endisatagproof
\isanewline}%
\SNIP{lemma:OclAllInstances-at-preCAD-Model-exec-4}{%
\isatagproof
\ \ \isakeywordONE{by}\isamarkupfalse%
{\isacharparenleft}{\kern0pt}rule\ OclAllInstances{\isacharunderscore}{\kern0pt}generic\isactrlsub C\isactrlsub A\isactrlsub D\isactrlsub {\isacharunderscore}{\kern0pt}\isactrlsub M\isactrlsub o\isactrlsub d\isactrlsub e\isactrlsub l{\isacharunderscore}{\kern0pt}exec{\isacharparenright}{\kern0pt}\endisatagproof
\isadelimproof
\endisadelimproof
}%
\SNIP{lemma:OclAllInstances-at-preNamespace-exec-0}{%
\setisabellecontext{Brake{\isacharunderscore}{\kern0pt}System}%
\isakeywordONE{lemma}\isamarkupfalse%
\ OclAllInstances{\isacharunderscore}{\kern0pt}at{\isacharunderscore}{\kern0pt}pre\isactrlsub N\isactrlsub a\isactrlsub m\isactrlsub e\isactrlsub s\isactrlsub p\isactrlsub a\isactrlsub c\isactrlsub e{\isacharunderscore}{\kern0pt}exec{\isacharcolon}{\kern0pt}\isanewline}%
\SNIP{lemma:OclAllInstances-at-preNamespace-exec-1}{%
\ \ {\isachardoublequoteopen}Namespace\ {\isachardot}{\kern0pt}allInstances{\isacharat}{\kern0pt}pre{\isacharparenleft}{\kern0pt}{\isacharparenright}{\kern0pt}\ {\isacharequal}{\kern0pt}\isanewline}%
\SNIP{lemma:OclAllInstances-at-preNamespace-exec-2}{%
\ \ \ \ \ \ \ \ {\isacharparenleft}{\kern0pt}{\isasymlambda}\ {\isasymtau}\ {\isacharcolon}{\kern0pt}{\isacharcolon}{\kern0pt}\ {\isasymAA}\ st{\isachardot}{\kern0pt}\ Abs{\isacharunderscore}{\kern0pt}Set\isactrlsub b\isactrlsub a\isactrlsub s\isactrlsub e\ {\isasymlfloor}{\isasymlfloor}Some\ {\isacharbackquote}{\kern0pt}\ Namespace\ {\isacharbackquote}{\kern0pt}\ ran\ {\isacharparenleft}{\kern0pt}heap\ {\isacharparenleft}{\kern0pt}pre\isactrlsub s\isactrlsub t\isactrlsub a\isactrlsub t\isactrlsub e\ {\isasymtau}{\isacharparenright}{\kern0pt}{\isacharparenright}{\kern0pt}{\isasymrfloor}{\isasymrfloor}{\isacharparenright}{\kern0pt}{\isachardoublequoteclose}\isadelimproof
\endisadelimproof
\isanewline}%
\SNIP{lemma:OclAllInstances-at-preNamespace-exec-3}{%
\isadelimproof
\ \ \endisadelimproof
\isatagproof
\isakeywordONE{unfolding}\isamarkupfalse%
\ OclAllInstances{\isacharunderscore}{\kern0pt}at{\isacharunderscore}{\kern0pt}pre{\isacharunderscore}{\kern0pt}def\ pre\isactrlsub s\isactrlsub t\isactrlsub a\isactrlsub t\isactrlsub e{\isacharunderscore}{\kern0pt}def%
\endisatagproof
\isanewline}%
\SNIP{lemma:OclAllInstances-at-preNamespace-exec-4}{%
\isatagproof
\ \ \isakeywordONE{by}\isamarkupfalse%
{\isacharparenleft}{\kern0pt}rule\ OclAllInstances{\isacharunderscore}{\kern0pt}generic\isactrlsub N\isactrlsub a\isactrlsub m\isactrlsub e\isactrlsub s\isactrlsub p\isactrlsub a\isactrlsub c\isactrlsub e{\isacharunderscore}{\kern0pt}exec{\isacharparenright}{\kern0pt}\endisatagproof
\isadelimproof
\endisadelimproof
}%
\SNIP{lemma:OclAllInstances-at-preParameter-exec-0}{%
\setisabellecontext{Brake{\isacharunderscore}{\kern0pt}System}%
\isakeywordONE{lemma}\isamarkupfalse%
\ OclAllInstances{\isacharunderscore}{\kern0pt}at{\isacharunderscore}{\kern0pt}pre\isactrlsub P\isactrlsub a\isactrlsub r\isactrlsub a\isactrlsub m\isactrlsub e\isactrlsub t\isactrlsub e\isactrlsub r{\isacharunderscore}{\kern0pt}exec{\isacharcolon}{\kern0pt}\isanewline}%
\SNIP{lemma:OclAllInstances-at-preParameter-exec-1}{%
\ \ {\isachardoublequoteopen}Parameter\ {\isachardot}{\kern0pt}allInstances{\isacharat}{\kern0pt}pre{\isacharparenleft}{\kern0pt}{\isacharparenright}{\kern0pt}\ {\isacharequal}{\kern0pt}\isanewline}%
\SNIP{lemma:OclAllInstances-at-preParameter-exec-2}{%
\ \ \ \ \ \ \ \ {\isacharparenleft}{\kern0pt}{\isasymlambda}\ {\isasymtau}\ {\isacharcolon}{\kern0pt}{\isacharcolon}{\kern0pt}\ {\isasymAA}\ st{\isachardot}{\kern0pt}\ Abs{\isacharunderscore}{\kern0pt}Set\isactrlsub b\isactrlsub a\isactrlsub s\isactrlsub e\ {\isasymlfloor}{\isasymlfloor}Some\ {\isacharbackquote}{\kern0pt}\ Parameter\ {\isacharbackquote}{\kern0pt}\ ran\ {\isacharparenleft}{\kern0pt}heap\ {\isacharparenleft}{\kern0pt}pre\isactrlsub s\isactrlsub t\isactrlsub a\isactrlsub t\isactrlsub e\ {\isasymtau}{\isacharparenright}{\kern0pt}{\isacharparenright}{\kern0pt}{\isasymrfloor}{\isasymrfloor}{\isacharparenright}{\kern0pt}{\isachardoublequoteclose}\isadelimproof
\endisadelimproof
\isanewline}%
\SNIP{lemma:OclAllInstances-at-preParameter-exec-3}{%
\isadelimproof
\ \ \endisadelimproof
\isatagproof
\isakeywordONE{unfolding}\isamarkupfalse%
\ OclAllInstances{\isacharunderscore}{\kern0pt}at{\isacharunderscore}{\kern0pt}pre{\isacharunderscore}{\kern0pt}def\ pre\isactrlsub s\isactrlsub t\isactrlsub a\isactrlsub t\isactrlsub e{\isacharunderscore}{\kern0pt}def%
\endisatagproof
\isanewline}%
\SNIP{lemma:OclAllInstances-at-preParameter-exec-4}{%
\isatagproof
\ \ \isakeywordONE{by}\isamarkupfalse%
{\isacharparenleft}{\kern0pt}rule\ OclAllInstances{\isacharunderscore}{\kern0pt}generic\isactrlsub P\isactrlsub a\isactrlsub r\isactrlsub a\isactrlsub m\isactrlsub e\isactrlsub t\isactrlsub e\isactrlsub r{\isacharunderscore}{\kern0pt}exec{\isacharparenright}{\kern0pt}\endisatagproof
\isadelimproof
\endisadelimproof
}%
\SNIP{lemma:OclAllInstances-at-preNumericParameter-exec-0}{%
\setisabellecontext{Brake{\isacharunderscore}{\kern0pt}System}%
\isakeywordONE{lemma}\isamarkupfalse%
\ OclAllInstances{\isacharunderscore}{\kern0pt}at{\isacharunderscore}{\kern0pt}pre\isactrlsub N\isactrlsub u\isactrlsub m\isactrlsub e\isactrlsub r\isactrlsub i\isactrlsub c\isactrlsub P\isactrlsub a\isactrlsub r\isactrlsub a\isactrlsub m\isactrlsub e\isactrlsub t\isactrlsub e\isactrlsub r{\isacharunderscore}{\kern0pt}exec{\isacharcolon}{\kern0pt}\isanewline}%
\SNIP{lemma:OclAllInstances-at-preNumericParameter-exec-1}{%
\ \ {\isachardoublequoteopen}NumericParameter\ {\isachardot}{\kern0pt}allInstances{\isacharat}{\kern0pt}pre{\isacharparenleft}{\kern0pt}{\isacharparenright}{\kern0pt}\ {\isacharequal}{\kern0pt}\isanewline}%
\SNIP{lemma:OclAllInstances-at-preNumericParameter-exec-2}{%
\ \ \ \ \ \ \ \ {\isacharparenleft}{\kern0pt}{\isasymlambda}\ {\isasymtau}\ {\isacharcolon}{\kern0pt}{\isacharcolon}{\kern0pt}\ {\isasymAA}\ st{\isachardot}{\kern0pt}\isanewline}%
\SNIP{lemma:OclAllInstances-at-preNumericParameter-exec-3}{%
\ \ \ \ \ \ \ \ \ \ Abs{\isacharunderscore}{\kern0pt}Set\isactrlsub b\isactrlsub a\isactrlsub s\isactrlsub e\ {\isasymlfloor}{\isasymlfloor}Some\ {\isacharbackquote}{\kern0pt}\ NumericParameter\ {\isacharbackquote}{\kern0pt}\ ran\ {\isacharparenleft}{\kern0pt}heap\ {\isacharparenleft}{\kern0pt}pre\isactrlsub s\isactrlsub t\isactrlsub a\isactrlsub t\isactrlsub e\ {\isasymtau}{\isacharparenright}{\kern0pt}{\isacharparenright}{\kern0pt}{\isasymrfloor}{\isasymrfloor}{\isacharparenright}{\kern0pt}{\isachardoublequoteclose}\isadelimproof
\endisadelimproof
\isanewline}%
\SNIP{lemma:OclAllInstances-at-preNumericParameter-exec-4}{%
\isadelimproof
\ \ \endisadelimproof
\isatagproof
\isakeywordONE{unfolding}\isamarkupfalse%
\ OclAllInstances{\isacharunderscore}{\kern0pt}at{\isacharunderscore}{\kern0pt}pre{\isacharunderscore}{\kern0pt}def\ pre\isactrlsub s\isactrlsub t\isactrlsub a\isactrlsub t\isactrlsub e{\isacharunderscore}{\kern0pt}def%
\endisatagproof
\isanewline}%
\SNIP{lemma:OclAllInstances-at-preNumericParameter-exec-5}{%
\isatagproof
\ \ \isakeywordONE{by}\isamarkupfalse%
{\isacharparenleft}{\kern0pt}rule\ OclAllInstances{\isacharunderscore}{\kern0pt}generic\isactrlsub N\isactrlsub u\isactrlsub m\isactrlsub e\isactrlsub r\isactrlsub i\isactrlsub c\isactrlsub P\isactrlsub a\isactrlsub r\isactrlsub a\isactrlsub m\isactrlsub e\isactrlsub t\isactrlsub e\isactrlsub r{\isacharunderscore}{\kern0pt}exec{\isacharparenright}{\kern0pt}\endisatagproof
\isadelimproof
\endisadelimproof
}%
\SNIP{lemma:OclAllInstances-at-preStringParameter-exec-0}{%
\setisabellecontext{Brake{\isacharunderscore}{\kern0pt}System}%
\isakeywordONE{lemma}\isamarkupfalse%
\ OclAllInstances{\isacharunderscore}{\kern0pt}at{\isacharunderscore}{\kern0pt}pre\isactrlsub S\isactrlsub t\isactrlsub r\isactrlsub i\isactrlsub n\isactrlsub g\isactrlsub P\isactrlsub a\isactrlsub r\isactrlsub a\isactrlsub m\isactrlsub e\isactrlsub t\isactrlsub e\isactrlsub r{\isacharunderscore}{\kern0pt}exec{\isacharcolon}{\kern0pt}\isanewline}%
\SNIP{lemma:OclAllInstances-at-preStringParameter-exec-1}{%
\ \ {\isachardoublequoteopen}StringParameter\ {\isachardot}{\kern0pt}allInstances{\isacharat}{\kern0pt}pre{\isacharparenleft}{\kern0pt}{\isacharparenright}{\kern0pt}\ {\isacharequal}{\kern0pt}\isanewline}%
\SNIP{lemma:OclAllInstances-at-preStringParameter-exec-2}{%
\ \ \ \ \ \ \ \ {\isacharparenleft}{\kern0pt}{\isasymlambda}\ {\isasymtau}\ {\isacharcolon}{\kern0pt}{\isacharcolon}{\kern0pt}\ {\isasymAA}\ st{\isachardot}{\kern0pt}\ Abs{\isacharunderscore}{\kern0pt}Set\isactrlsub b\isactrlsub a\isactrlsub s\isactrlsub e\ {\isasymlfloor}{\isasymlfloor}Some\ {\isacharbackquote}{\kern0pt}\ StringParameter\ {\isacharbackquote}{\kern0pt}\ ran\ {\isacharparenleft}{\kern0pt}heap\ {\isacharparenleft}{\kern0pt}pre\isactrlsub s\isactrlsub t\isactrlsub a\isactrlsub t\isactrlsub e\ {\isasymtau}{\isacharparenright}{\kern0pt}{\isacharparenright}{\kern0pt}{\isasymrfloor}{\isasymrfloor}{\isacharparenright}{\kern0pt}{\isachardoublequoteclose}\isadelimproof
\endisadelimproof
\isanewline}%
\SNIP{lemma:OclAllInstances-at-preStringParameter-exec-3}{%
\isadelimproof
\ \ \endisadelimproof
\isatagproof
\isakeywordONE{unfolding}\isamarkupfalse%
\ OclAllInstances{\isacharunderscore}{\kern0pt}at{\isacharunderscore}{\kern0pt}pre{\isacharunderscore}{\kern0pt}def\ pre\isactrlsub s\isactrlsub t\isactrlsub a\isactrlsub t\isactrlsub e{\isacharunderscore}{\kern0pt}def%
\endisatagproof
\isanewline}%
\SNIP{lemma:OclAllInstances-at-preStringParameter-exec-4}{%
\isatagproof
\ \ \isakeywordONE{by}\isamarkupfalse%
{\isacharparenleft}{\kern0pt}rule\ OclAllInstances{\isacharunderscore}{\kern0pt}generic\isactrlsub S\isactrlsub t\isactrlsub r\isactrlsub i\isactrlsub n\isactrlsub g\isactrlsub P\isactrlsub a\isactrlsub r\isactrlsub a\isactrlsub m\isactrlsub e\isactrlsub t\isactrlsub e\isactrlsub r{\isacharunderscore}{\kern0pt}exec{\isacharparenright}{\kern0pt}\endisatagproof
\isadelimproof
\endisadelimproof
}%
\SNIP{lemma:OclAllInstances-at-preBooleanParameter-exec-0}{%
\setisabellecontext{Brake{\isacharunderscore}{\kern0pt}System}%
\isakeywordONE{lemma}\isamarkupfalse%
\ OclAllInstances{\isacharunderscore}{\kern0pt}at{\isacharunderscore}{\kern0pt}pre\isactrlsub B\isactrlsub o\isactrlsub o\isactrlsub l\isactrlsub e\isactrlsub a\isactrlsub n\isactrlsub P\isactrlsub a\isactrlsub r\isactrlsub a\isactrlsub m\isactrlsub e\isactrlsub t\isactrlsub e\isactrlsub r{\isacharunderscore}{\kern0pt}exec{\isacharcolon}{\kern0pt}\isanewline}%
\SNIP{lemma:OclAllInstances-at-preBooleanParameter-exec-1}{%
\ \ {\isachardoublequoteopen}BooleanParameter\ {\isachardot}{\kern0pt}allInstances{\isacharat}{\kern0pt}pre{\isacharparenleft}{\kern0pt}{\isacharparenright}{\kern0pt}\ {\isacharequal}{\kern0pt}\isanewline}%
\SNIP{lemma:OclAllInstances-at-preBooleanParameter-exec-2}{%
\ \ \ \ \ \ \ \ {\isacharparenleft}{\kern0pt}{\isasymlambda}\ {\isasymtau}\ {\isacharcolon}{\kern0pt}{\isacharcolon}{\kern0pt}\ {\isasymAA}\ st{\isachardot}{\kern0pt}\isanewline}%
\SNIP{lemma:OclAllInstances-at-preBooleanParameter-exec-3}{%
\ \ \ \ \ \ \ \ \ \ Abs{\isacharunderscore}{\kern0pt}Set\isactrlsub b\isactrlsub a\isactrlsub s\isactrlsub e\ {\isasymlfloor}{\isasymlfloor}Some\ {\isacharbackquote}{\kern0pt}\ BooleanParameter\ {\isacharbackquote}{\kern0pt}\ ran\ {\isacharparenleft}{\kern0pt}heap\ {\isacharparenleft}{\kern0pt}pre\isactrlsub s\isactrlsub t\isactrlsub a\isactrlsub t\isactrlsub e\ {\isasymtau}{\isacharparenright}{\kern0pt}{\isacharparenright}{\kern0pt}{\isasymrfloor}{\isasymrfloor}{\isacharparenright}{\kern0pt}{\isachardoublequoteclose}\isadelimproof
\endisadelimproof
\isanewline}%
\SNIP{lemma:OclAllInstances-at-preBooleanParameter-exec-4}{%
\isadelimproof
\ \ \endisadelimproof
\isatagproof
\isakeywordONE{unfolding}\isamarkupfalse%
\ OclAllInstances{\isacharunderscore}{\kern0pt}at{\isacharunderscore}{\kern0pt}pre{\isacharunderscore}{\kern0pt}def\ pre\isactrlsub s\isactrlsub t\isactrlsub a\isactrlsub t\isactrlsub e{\isacharunderscore}{\kern0pt}def%
\endisatagproof
\isanewline}%
\SNIP{lemma:OclAllInstances-at-preBooleanParameter-exec-5}{%
\isatagproof
\ \ \isakeywordONE{by}\isamarkupfalse%
{\isacharparenleft}{\kern0pt}rule\ OclAllInstances{\isacharunderscore}{\kern0pt}generic\isactrlsub B\isactrlsub o\isactrlsub o\isactrlsub l\isactrlsub e\isactrlsub a\isactrlsub n\isactrlsub P\isactrlsub a\isactrlsub r\isactrlsub a\isactrlsub m\isactrlsub e\isactrlsub t\isactrlsub e\isactrlsub r{\isacharunderscore}{\kern0pt}exec{\isacharparenright}{\kern0pt}\endisatagproof
\isadelimproof
\endisadelimproof
}%
\SNIP{subsubsection:14a4d5-0}{%
\setisabellecontext{Brake{\isacharunderscore}{\kern0pt}System}%
\isadelimdocument
\endisadelimdocument
\isatagdocument
OclIsTypeOf Lemmas\isamarkuptrue%
\endisatagdocument
\isadelimdocument
\endisadelimdocument
}%
\SNIP{lemma:BrakeSystem-allInstances-generic-oclIsTypeOfBrakeSystem1-0}{%
\setisabellecontext{Brake{\isacharunderscore}{\kern0pt}System}%
\isakeywordONE{lemma}\isamarkupfalse%
\ BrakeSystem{\isacharunderscore}{\kern0pt}allInstances{\isacharunderscore}{\kern0pt}generic{\isacharunderscore}{\kern0pt}oclIsTypeOf\isactrlsub B\isactrlsub r\isactrlsub a\isactrlsub k\isactrlsub e\isactrlsub S\isactrlsub y\isactrlsub s\isactrlsub t\isactrlsub e\isactrlsub m{\isadigit{1}}{\isacharcolon}{\kern0pt}\isanewline}%
\SNIP{lemma:BrakeSystem-allInstances-generic-oclIsTypeOfBrakeSystem1-1}{%
\ \ \isakeywordTWO{fixes}\ pre{\isacharunderscore}{\kern0pt}post\ {\isacharcolon}{\kern0pt}{\isacharcolon}{\kern0pt}\ {\isachardoublequoteopen}{\isacharparenleft}{\kern0pt}{\isasymAA}{\isacharcomma}{\kern0pt}\ {\isasymAA}\ state{\isacharparenright}{\kern0pt}\ val{\isachardoublequoteclose}\isanewline}%
\SNIP{lemma:BrakeSystem-allInstances-generic-oclIsTypeOfBrakeSystem1-2}{%
\ \ \isakeywordTWO{assumes}\ {\isacharbrackleft}{\kern0pt}simp{\isacharbrackright}{\kern0pt}{\isacharcolon}{\kern0pt}\ {\isachardoublequoteopen}{\isasymAnd}\ x\ {\isacharcolon}{\kern0pt}{\isacharcolon}{\kern0pt}\ {\isasymAA}\ state{\isachardot}{\kern0pt}\ pre{\isacharunderscore}{\kern0pt}post\ {\isacharparenleft}{\kern0pt}x{\isacharcomma}{\kern0pt}\ x{\isacharparenright}{\kern0pt}\ {\isacharequal}{\kern0pt}\ x{\isachardoublequoteclose}\isanewline}%
\SNIP{lemma:BrakeSystem-allInstances-generic-oclIsTypeOfBrakeSystem1-3}{%
\ \ \isakeywordTWO{shows}\ {\isachardoublequoteopen}{\isasymexists}\ {\isasymtau}\ {\isacharcolon}{\kern0pt}{\isacharcolon}{\kern0pt}\ {\isasymAA}\ st{\isachardot}{\kern0pt}\isanewline}%
\SNIP{lemma:BrakeSystem-allInstances-generic-oclIsTypeOfBrakeSystem1-4}{%
\ \ \ \ \ \ \ \ \ \ \ \ {\isacharparenleft}{\kern0pt}{\isasymtau}\ {\isasymTurnstile}\ {\isacharparenleft}{\kern0pt}{\isacharparenleft}{\kern0pt}OclAllInstances{\isacharunderscore}{\kern0pt}generic\ pre{\isacharunderscore}{\kern0pt}post\ BrakeSystem{\isacharparenright}{\kern0pt}\isanewline}%
\SNIP{lemma:BrakeSystem-allInstances-generic-oclIsTypeOfBrakeSystem1-5}{%
\ \ \ \ \ \ \ \ \ \ \ \ \ \ \ \ \ \ \ \ \ \ {\isacharminus}{\kern0pt}{\isachargreater}{\kern0pt}forAll\isactrlsub S\isactrlsub e\isactrlsub t{\isacharparenleft}{\kern0pt}X\ {\isacharbar}{\kern0pt}\ X\ {\isachardot}{\kern0pt}oclIsTypeOf{\isacharparenleft}{\kern0pt}BrakeSystem{\isacharparenright}{\kern0pt}{\isacharparenright}{\kern0pt}{\isacharparenright}{\kern0pt}{\isacharparenright}{\kern0pt}{\isachardoublequoteclose}\isadelimproof
\endisadelimproof
\isanewline}%
\SNIP{lemma:BrakeSystem-allInstances-generic-oclIsTypeOfBrakeSystem1-6}{%
\isadelimproof
\ \ \endisadelimproof
\isatagproof
\isakeywordONE{unfolding}\isamarkupfalse%
\ OclAllInstances{\isacharunderscore}{\kern0pt}generic{\isacharunderscore}{\kern0pt}defined{\isacharbrackleft}{\kern0pt}simplified\ OclValid{\isacharunderscore}{\kern0pt}def{\isacharbrackright}{\kern0pt}\ UML{\isacharunderscore}{\kern0pt}Set{\isachardot}{\kern0pt}OclForall{\isacharunderscore}{\kern0pt}def%
\endisatagproof
\isanewline}%
\SNIP{lemma:BrakeSystem-allInstances-generic-oclIsTypeOfBrakeSystem1-7}{%
\isatagproof
\ \ \isakeywordONE{unfolding}\isamarkupfalse%
\ OclAllInstances{\isacharunderscore}{\kern0pt}generic{\isacharunderscore}{\kern0pt}def%
\endisatagproof
\isanewline}%
\SNIP{lemma:BrakeSystem-allInstances-generic-oclIsTypeOfBrakeSystem1-8}{%
\isatagproof
\ \ \isakeywordONE{apply}\isamarkupfalse%
{\isacharparenleft}{\kern0pt}rule{\isacharunderscore}{\kern0pt}tac\ x\ {\isacharequal}{\kern0pt}\ {\isasymtau}\isactrlsub {\isadigit{0}}\ \isakeywordTWO{in}\ exI{\isacharparenright}{\kern0pt}%
\endisatagproof
\isanewline}%
\SNIP{lemma:BrakeSystem-allInstances-generic-oclIsTypeOfBrakeSystem1-9}{%
\isatagproof
\ \ \isakeywordONE{unfolding}\isamarkupfalse%
\ {\isasymtau}\isactrlsub {\isadigit{0}}{\isacharunderscore}{\kern0pt}def\ OclValid{\isacharunderscore}{\kern0pt}def%
\endisatagproof
\isanewline}%
\SNIP{lemma:BrakeSystem-allInstances-generic-oclIsTypeOfBrakeSystem1-10}{%
\isatagproof
\ \ \isakeywordONE{apply}\isamarkupfalse%
{\isacharparenleft}{\kern0pt}subst\ {\isacharparenleft}{\kern0pt}{\isadigit{1}}\ {\isadigit{2}}\ {\isadigit{3}}{\isacharparenright}{\kern0pt}\ Abs{\isacharunderscore}{\kern0pt}Set\isactrlsub b\isactrlsub a\isactrlsub s\isactrlsub e{\isacharunderscore}{\kern0pt}inverse{\isacharparenright}{\kern0pt}%
\endisatagproof
\isanewline}%
\SNIP{lemma:BrakeSystem-allInstances-generic-oclIsTypeOfBrakeSystem1-11}{%
\isatagproof
\ \ \isakeywordONE{by}\isamarkupfalse%
\ simp{\isacharunderscore}{\kern0pt}all\endisatagproof
\isadelimproof
\endisadelimproof
}%
\SNIP{lemma:BrakeComponent-allInstances-generic-oclIsTypeOfBrakeComponent1-0}{%
\setisabellecontext{Brake{\isacharunderscore}{\kern0pt}System}%
\isakeywordONE{lemma}\isamarkupfalse%
\ BrakeComponent{\isacharunderscore}{\kern0pt}allInstances{\isacharunderscore}{\kern0pt}generic{\isacharunderscore}{\kern0pt}oclIsTypeOf\isactrlsub B\isactrlsub r\isactrlsub a\isactrlsub k\isactrlsub e\isactrlsub C\isactrlsub o\isactrlsub m\isactrlsub p\isactrlsub o\isactrlsub n\isactrlsub e\isactrlsub n\isactrlsub t{\isadigit{1}}{\isacharcolon}{\kern0pt}\isanewline}%
\SNIP{lemma:BrakeComponent-allInstances-generic-oclIsTypeOfBrakeComponent1-1}{%
\ \ \isakeywordTWO{fixes}\ pre{\isacharunderscore}{\kern0pt}post\ {\isacharcolon}{\kern0pt}{\isacharcolon}{\kern0pt}\ {\isachardoublequoteopen}{\isacharparenleft}{\kern0pt}{\isasymAA}{\isacharcomma}{\kern0pt}\ {\isasymAA}\ state{\isacharparenright}{\kern0pt}\ val{\isachardoublequoteclose}\isanewline}%
\SNIP{lemma:BrakeComponent-allInstances-generic-oclIsTypeOfBrakeComponent1-2}{%
\ \ \isakeywordTWO{assumes}\ {\isacharbrackleft}{\kern0pt}simp{\isacharbrackright}{\kern0pt}{\isacharcolon}{\kern0pt}\ {\isachardoublequoteopen}{\isasymAnd}\ x\ {\isacharcolon}{\kern0pt}{\isacharcolon}{\kern0pt}\ {\isasymAA}\ state{\isachardot}{\kern0pt}\ pre{\isacharunderscore}{\kern0pt}post\ {\isacharparenleft}{\kern0pt}x{\isacharcomma}{\kern0pt}\ x{\isacharparenright}{\kern0pt}\ {\isacharequal}{\kern0pt}\ x{\isachardoublequoteclose}\isanewline}%
\SNIP{lemma:BrakeComponent-allInstances-generic-oclIsTypeOfBrakeComponent1-3}{%
\ \ \isakeywordTWO{shows}\ {\isachardoublequoteopen}{\isasymexists}\ {\isasymtau}\ {\isacharcolon}{\kern0pt}{\isacharcolon}{\kern0pt}\ {\isasymAA}\ st{\isachardot}{\kern0pt}\isanewline}%
\SNIP{lemma:BrakeComponent-allInstances-generic-oclIsTypeOfBrakeComponent1-4}{%
\ \ \ \ \ \ \ \ \ \ \ \ {\isacharparenleft}{\kern0pt}{\isasymtau}\ {\isasymTurnstile}\ {\isacharparenleft}{\kern0pt}{\isacharparenleft}{\kern0pt}OclAllInstances{\isacharunderscore}{\kern0pt}generic\ pre{\isacharunderscore}{\kern0pt}post\ BrakeComponent{\isacharparenright}{\kern0pt}\isanewline}%
\SNIP{lemma:BrakeComponent-allInstances-generic-oclIsTypeOfBrakeComponent1-5}{%
\ \ \ \ \ \ \ \ \ \ \ \ \ \ \ \ \ \ \ \ \ \ {\isacharminus}{\kern0pt}{\isachargreater}{\kern0pt}forAll\isactrlsub S\isactrlsub e\isactrlsub t{\isacharparenleft}{\kern0pt}X\ {\isacharbar}{\kern0pt}\ X\ {\isachardot}{\kern0pt}oclIsTypeOf{\isacharparenleft}{\kern0pt}BrakeComponent{\isacharparenright}{\kern0pt}{\isacharparenright}{\kern0pt}{\isacharparenright}{\kern0pt}{\isacharparenright}{\kern0pt}{\isachardoublequoteclose}\isadelimproof
\endisadelimproof
\isanewline}%
\SNIP{lemma:BrakeComponent-allInstances-generic-oclIsTypeOfBrakeComponent1-6}{%
\isadelimproof
\ \ \endisadelimproof
\isatagproof
\isakeywordONE{unfolding}\isamarkupfalse%
\ OclAllInstances{\isacharunderscore}{\kern0pt}generic{\isacharunderscore}{\kern0pt}defined{\isacharbrackleft}{\kern0pt}simplified\ OclValid{\isacharunderscore}{\kern0pt}def{\isacharbrackright}{\kern0pt}\ UML{\isacharunderscore}{\kern0pt}Set{\isachardot}{\kern0pt}OclForall{\isacharunderscore}{\kern0pt}def%
\endisatagproof
\isanewline}%
\SNIP{lemma:BrakeComponent-allInstances-generic-oclIsTypeOfBrakeComponent1-7}{%
\isatagproof
\ \ \isakeywordONE{unfolding}\isamarkupfalse%
\ OclAllInstances{\isacharunderscore}{\kern0pt}generic{\isacharunderscore}{\kern0pt}def%
\endisatagproof
\isanewline}%
\SNIP{lemma:BrakeComponent-allInstances-generic-oclIsTypeOfBrakeComponent1-8}{%
\isatagproof
\ \ \isakeywordONE{apply}\isamarkupfalse%
{\isacharparenleft}{\kern0pt}rule{\isacharunderscore}{\kern0pt}tac\ x\ {\isacharequal}{\kern0pt}\ {\isasymtau}\isactrlsub {\isadigit{0}}\ \isakeywordTWO{in}\ exI{\isacharparenright}{\kern0pt}%
\endisatagproof
\isanewline}%
\SNIP{lemma:BrakeComponent-allInstances-generic-oclIsTypeOfBrakeComponent1-9}{%
\isatagproof
\ \ \isakeywordONE{unfolding}\isamarkupfalse%
\ {\isasymtau}\isactrlsub {\isadigit{0}}{\isacharunderscore}{\kern0pt}def\ OclValid{\isacharunderscore}{\kern0pt}def%
\endisatagproof
\isanewline}%
\SNIP{lemma:BrakeComponent-allInstances-generic-oclIsTypeOfBrakeComponent1-10}{%
\isatagproof
\ \ \isakeywordONE{apply}\isamarkupfalse%
{\isacharparenleft}{\kern0pt}subst\ {\isacharparenleft}{\kern0pt}{\isadigit{1}}\ {\isadigit{2}}\ {\isadigit{3}}{\isacharparenright}{\kern0pt}\ Abs{\isacharunderscore}{\kern0pt}Set\isactrlsub b\isactrlsub a\isactrlsub s\isactrlsub e{\isacharunderscore}{\kern0pt}inverse{\isacharparenright}{\kern0pt}%
\endisatagproof
\isanewline}%
\SNIP{lemma:BrakeComponent-allInstances-generic-oclIsTypeOfBrakeComponent1-11}{%
\isatagproof
\ \ \isakeywordONE{by}\isamarkupfalse%
\ simp{\isacharunderscore}{\kern0pt}all\endisatagproof
\isadelimproof
\endisadelimproof
}%
\SNIP{lemma:ABSSensor-allInstances-generic-oclIsTypeOfABSSensor1-0}{%
\setisabellecontext{Brake{\isacharunderscore}{\kern0pt}System}%
\isakeywordONE{lemma}\isamarkupfalse%
\ ABSSensor{\isacharunderscore}{\kern0pt}allInstances{\isacharunderscore}{\kern0pt}generic{\isacharunderscore}{\kern0pt}oclIsTypeOf\isactrlsub A\isactrlsub B\isactrlsub S\isactrlsub S\isactrlsub e\isactrlsub n\isactrlsub s\isactrlsub o\isactrlsub r{\isadigit{1}}{\isacharcolon}{\kern0pt}\isanewline}%
\SNIP{lemma:ABSSensor-allInstances-generic-oclIsTypeOfABSSensor1-1}{%
\ \ \isakeywordTWO{fixes}\ pre{\isacharunderscore}{\kern0pt}post\ {\isacharcolon}{\kern0pt}{\isacharcolon}{\kern0pt}\ {\isachardoublequoteopen}{\isacharparenleft}{\kern0pt}{\isasymAA}{\isacharcomma}{\kern0pt}\ {\isasymAA}\ state{\isacharparenright}{\kern0pt}\ val{\isachardoublequoteclose}\isanewline}%
\SNIP{lemma:ABSSensor-allInstances-generic-oclIsTypeOfABSSensor1-2}{%
\ \ \isakeywordTWO{assumes}\ {\isacharbrackleft}{\kern0pt}simp{\isacharbrackright}{\kern0pt}{\isacharcolon}{\kern0pt}\ {\isachardoublequoteopen}{\isasymAnd}\ x\ {\isacharcolon}{\kern0pt}{\isacharcolon}{\kern0pt}\ {\isasymAA}\ state{\isachardot}{\kern0pt}\ pre{\isacharunderscore}{\kern0pt}post\ {\isacharparenleft}{\kern0pt}x{\isacharcomma}{\kern0pt}\ x{\isacharparenright}{\kern0pt}\ {\isacharequal}{\kern0pt}\ x{\isachardoublequoteclose}\isanewline}%
\SNIP{lemma:ABSSensor-allInstances-generic-oclIsTypeOfABSSensor1-3}{%
\ \ \isakeywordTWO{shows}\ {\isachardoublequoteopen}{\isasymexists}\ {\isasymtau}\ {\isacharcolon}{\kern0pt}{\isacharcolon}{\kern0pt}\ {\isasymAA}\ st{\isachardot}{\kern0pt}\isanewline}%
\SNIP{lemma:ABSSensor-allInstances-generic-oclIsTypeOfABSSensor1-4}{%
\ \ \ \ \ \ \ \ \ \ \ \ {\isacharparenleft}{\kern0pt}{\isasymtau}\ {\isasymTurnstile}\ {\isacharparenleft}{\kern0pt}{\isacharparenleft}{\kern0pt}OclAllInstances{\isacharunderscore}{\kern0pt}generic\ pre{\isacharunderscore}{\kern0pt}post\ ABSSensor{\isacharparenright}{\kern0pt}\isanewline}%
\SNIP{lemma:ABSSensor-allInstances-generic-oclIsTypeOfABSSensor1-5}{%
\ \ \ \ \ \ \ \ \ \ \ \ \ \ \ \ \ \ \ \ \ \ {\isacharminus}{\kern0pt}{\isachargreater}{\kern0pt}forAll\isactrlsub S\isactrlsub e\isactrlsub t{\isacharparenleft}{\kern0pt}X\ {\isacharbar}{\kern0pt}\ X\ {\isachardot}{\kern0pt}oclIsTypeOf{\isacharparenleft}{\kern0pt}ABSSensor{\isacharparenright}{\kern0pt}{\isacharparenright}{\kern0pt}{\isacharparenright}{\kern0pt}{\isacharparenright}{\kern0pt}{\isachardoublequoteclose}\isadelimproof
\endisadelimproof
\isanewline}%
\SNIP{lemma:ABSSensor-allInstances-generic-oclIsTypeOfABSSensor1-6}{%
\isadelimproof
\ \ \endisadelimproof
\isatagproof
\isakeywordONE{unfolding}\isamarkupfalse%
\ OclAllInstances{\isacharunderscore}{\kern0pt}generic{\isacharunderscore}{\kern0pt}defined{\isacharbrackleft}{\kern0pt}simplified\ OclValid{\isacharunderscore}{\kern0pt}def{\isacharbrackright}{\kern0pt}\ UML{\isacharunderscore}{\kern0pt}Set{\isachardot}{\kern0pt}OclForall{\isacharunderscore}{\kern0pt}def%
\endisatagproof
\isanewline}%
\SNIP{lemma:ABSSensor-allInstances-generic-oclIsTypeOfABSSensor1-7}{%
\isatagproof
\ \ \isakeywordONE{unfolding}\isamarkupfalse%
\ OclAllInstances{\isacharunderscore}{\kern0pt}generic{\isacharunderscore}{\kern0pt}def%
\endisatagproof
\isanewline}%
\SNIP{lemma:ABSSensor-allInstances-generic-oclIsTypeOfABSSensor1-8}{%
\isatagproof
\ \ \isakeywordONE{apply}\isamarkupfalse%
{\isacharparenleft}{\kern0pt}rule{\isacharunderscore}{\kern0pt}tac\ x\ {\isacharequal}{\kern0pt}\ {\isasymtau}\isactrlsub {\isadigit{0}}\ \isakeywordTWO{in}\ exI{\isacharparenright}{\kern0pt}%
\endisatagproof
\isanewline}%
\SNIP{lemma:ABSSensor-allInstances-generic-oclIsTypeOfABSSensor1-9}{%
\isatagproof
\ \ \isakeywordONE{unfolding}\isamarkupfalse%
\ {\isasymtau}\isactrlsub {\isadigit{0}}{\isacharunderscore}{\kern0pt}def\ OclValid{\isacharunderscore}{\kern0pt}def%
\endisatagproof
\isanewline}%
\SNIP{lemma:ABSSensor-allInstances-generic-oclIsTypeOfABSSensor1-10}{%
\isatagproof
\ \ \isakeywordONE{apply}\isamarkupfalse%
{\isacharparenleft}{\kern0pt}subst\ {\isacharparenleft}{\kern0pt}{\isadigit{1}}\ {\isadigit{2}}\ {\isadigit{3}}{\isacharparenright}{\kern0pt}\ Abs{\isacharunderscore}{\kern0pt}Set\isactrlsub b\isactrlsub a\isactrlsub s\isactrlsub e{\isacharunderscore}{\kern0pt}inverse{\isacharparenright}{\kern0pt}%
\endisatagproof
\isanewline}%
\SNIP{lemma:ABSSensor-allInstances-generic-oclIsTypeOfABSSensor1-11}{%
\isatagproof
\ \ \isakeywordONE{by}\isamarkupfalse%
\ simp{\isacharunderscore}{\kern0pt}all\endisatagproof
\isadelimproof
\endisadelimproof
}%
\SNIP{lemma:BrakeCaliper-allInstances-generic-oclIsTypeOfBrakeCaliper1-0}{%
\setisabellecontext{Brake{\isacharunderscore}{\kern0pt}System}%
\isakeywordONE{lemma}\isamarkupfalse%
\ BrakeCaliper{\isacharunderscore}{\kern0pt}allInstances{\isacharunderscore}{\kern0pt}generic{\isacharunderscore}{\kern0pt}oclIsTypeOf\isactrlsub B\isactrlsub r\isactrlsub a\isactrlsub k\isactrlsub e\isactrlsub C\isactrlsub a\isactrlsub l\isactrlsub i\isactrlsub p\isactrlsub e\isactrlsub r{\isadigit{1}}{\isacharcolon}{\kern0pt}\isanewline}%
\SNIP{lemma:BrakeCaliper-allInstances-generic-oclIsTypeOfBrakeCaliper1-1}{%
\ \ \isakeywordTWO{fixes}\ pre{\isacharunderscore}{\kern0pt}post\ {\isacharcolon}{\kern0pt}{\isacharcolon}{\kern0pt}\ {\isachardoublequoteopen}{\isacharparenleft}{\kern0pt}{\isasymAA}{\isacharcomma}{\kern0pt}\ {\isasymAA}\ state{\isacharparenright}{\kern0pt}\ val{\isachardoublequoteclose}\isanewline}%
\SNIP{lemma:BrakeCaliper-allInstances-generic-oclIsTypeOfBrakeCaliper1-2}{%
\ \ \isakeywordTWO{assumes}\ {\isacharbrackleft}{\kern0pt}simp{\isacharbrackright}{\kern0pt}{\isacharcolon}{\kern0pt}\ {\isachardoublequoteopen}{\isasymAnd}\ x\ {\isacharcolon}{\kern0pt}{\isacharcolon}{\kern0pt}\ {\isasymAA}\ state{\isachardot}{\kern0pt}\ pre{\isacharunderscore}{\kern0pt}post\ {\isacharparenleft}{\kern0pt}x{\isacharcomma}{\kern0pt}\ x{\isacharparenright}{\kern0pt}\ {\isacharequal}{\kern0pt}\ x{\isachardoublequoteclose}\isanewline}%
\SNIP{lemma:BrakeCaliper-allInstances-generic-oclIsTypeOfBrakeCaliper1-3}{%
\ \ \isakeywordTWO{shows}\ {\isachardoublequoteopen}{\isasymexists}\ {\isasymtau}\ {\isacharcolon}{\kern0pt}{\isacharcolon}{\kern0pt}\ {\isasymAA}\ st{\isachardot}{\kern0pt}\isanewline}%
\SNIP{lemma:BrakeCaliper-allInstances-generic-oclIsTypeOfBrakeCaliper1-4}{%
\ \ \ \ \ \ \ \ \ \ \ \ {\isacharparenleft}{\kern0pt}{\isasymtau}\ {\isasymTurnstile}\ {\isacharparenleft}{\kern0pt}{\isacharparenleft}{\kern0pt}OclAllInstances{\isacharunderscore}{\kern0pt}generic\ pre{\isacharunderscore}{\kern0pt}post\ BrakeCaliper{\isacharparenright}{\kern0pt}\isanewline}%
\SNIP{lemma:BrakeCaliper-allInstances-generic-oclIsTypeOfBrakeCaliper1-5}{%
\ \ \ \ \ \ \ \ \ \ \ \ \ \ \ \ \ \ \ \ \ \ {\isacharminus}{\kern0pt}{\isachargreater}{\kern0pt}forAll\isactrlsub S\isactrlsub e\isactrlsub t{\isacharparenleft}{\kern0pt}X\ {\isacharbar}{\kern0pt}\ X\ {\isachardot}{\kern0pt}oclIsTypeOf{\isacharparenleft}{\kern0pt}BrakeCaliper{\isacharparenright}{\kern0pt}{\isacharparenright}{\kern0pt}{\isacharparenright}{\kern0pt}{\isacharparenright}{\kern0pt}{\isachardoublequoteclose}\isadelimproof
\endisadelimproof
\isanewline}%
\SNIP{lemma:BrakeCaliper-allInstances-generic-oclIsTypeOfBrakeCaliper1-6}{%
\isadelimproof
\ \ \endisadelimproof
\isatagproof
\isakeywordONE{unfolding}\isamarkupfalse%
\ OclAllInstances{\isacharunderscore}{\kern0pt}generic{\isacharunderscore}{\kern0pt}defined{\isacharbrackleft}{\kern0pt}simplified\ OclValid{\isacharunderscore}{\kern0pt}def{\isacharbrackright}{\kern0pt}\ UML{\isacharunderscore}{\kern0pt}Set{\isachardot}{\kern0pt}OclForall{\isacharunderscore}{\kern0pt}def%
\endisatagproof
\isanewline}%
\SNIP{lemma:BrakeCaliper-allInstances-generic-oclIsTypeOfBrakeCaliper1-7}{%
\isatagproof
\ \ \isakeywordONE{unfolding}\isamarkupfalse%
\ OclAllInstances{\isacharunderscore}{\kern0pt}generic{\isacharunderscore}{\kern0pt}def%
\endisatagproof
\isanewline}%
\SNIP{lemma:BrakeCaliper-allInstances-generic-oclIsTypeOfBrakeCaliper1-8}{%
\isatagproof
\ \ \isakeywordONE{apply}\isamarkupfalse%
{\isacharparenleft}{\kern0pt}rule{\isacharunderscore}{\kern0pt}tac\ x\ {\isacharequal}{\kern0pt}\ {\isasymtau}\isactrlsub {\isadigit{0}}\ \isakeywordTWO{in}\ exI{\isacharparenright}{\kern0pt}%
\endisatagproof
\isanewline}%
\SNIP{lemma:BrakeCaliper-allInstances-generic-oclIsTypeOfBrakeCaliper1-9}{%
\isatagproof
\ \ \isakeywordONE{unfolding}\isamarkupfalse%
\ {\isasymtau}\isactrlsub {\isadigit{0}}{\isacharunderscore}{\kern0pt}def\ OclValid{\isacharunderscore}{\kern0pt}def%
\endisatagproof
\isanewline}%
\SNIP{lemma:BrakeCaliper-allInstances-generic-oclIsTypeOfBrakeCaliper1-10}{%
\isatagproof
\ \ \isakeywordONE{apply}\isamarkupfalse%
{\isacharparenleft}{\kern0pt}subst\ {\isacharparenleft}{\kern0pt}{\isadigit{1}}\ {\isadigit{2}}\ {\isadigit{3}}{\isacharparenright}{\kern0pt}\ Abs{\isacharunderscore}{\kern0pt}Set\isactrlsub b\isactrlsub a\isactrlsub s\isactrlsub e{\isacharunderscore}{\kern0pt}inverse{\isacharparenright}{\kern0pt}%
\endisatagproof
\isanewline}%
\SNIP{lemma:BrakeCaliper-allInstances-generic-oclIsTypeOfBrakeCaliper1-11}{%
\isatagproof
\ \ \isakeywordONE{by}\isamarkupfalse%
\ simp{\isacharunderscore}{\kern0pt}all\endisatagproof
\isadelimproof
\endisadelimproof
}%
\SNIP{lemma:BrakeHose-allInstances-generic-oclIsTypeOfBrakeHose1-0}{%
\setisabellecontext{Brake{\isacharunderscore}{\kern0pt}System}%
\isakeywordONE{lemma}\isamarkupfalse%
\ BrakeHose{\isacharunderscore}{\kern0pt}allInstances{\isacharunderscore}{\kern0pt}generic{\isacharunderscore}{\kern0pt}oclIsTypeOf\isactrlsub B\isactrlsub r\isactrlsub a\isactrlsub k\isactrlsub e\isactrlsub H\isactrlsub o\isactrlsub s\isactrlsub e{\isadigit{1}}{\isacharcolon}{\kern0pt}\isanewline}%
\SNIP{lemma:BrakeHose-allInstances-generic-oclIsTypeOfBrakeHose1-1}{%
\ \ \isakeywordTWO{fixes}\ pre{\isacharunderscore}{\kern0pt}post\ {\isacharcolon}{\kern0pt}{\isacharcolon}{\kern0pt}\ {\isachardoublequoteopen}{\isacharparenleft}{\kern0pt}{\isasymAA}{\isacharcomma}{\kern0pt}\ {\isasymAA}\ state{\isacharparenright}{\kern0pt}\ val{\isachardoublequoteclose}\isanewline}%
\SNIP{lemma:BrakeHose-allInstances-generic-oclIsTypeOfBrakeHose1-2}{%
\ \ \isakeywordTWO{assumes}\ {\isacharbrackleft}{\kern0pt}simp{\isacharbrackright}{\kern0pt}{\isacharcolon}{\kern0pt}\ {\isachardoublequoteopen}{\isasymAnd}\ x\ {\isacharcolon}{\kern0pt}{\isacharcolon}{\kern0pt}\ {\isasymAA}\ state{\isachardot}{\kern0pt}\ pre{\isacharunderscore}{\kern0pt}post\ {\isacharparenleft}{\kern0pt}x{\isacharcomma}{\kern0pt}\ x{\isacharparenright}{\kern0pt}\ {\isacharequal}{\kern0pt}\ x{\isachardoublequoteclose}\isanewline}%
\SNIP{lemma:BrakeHose-allInstances-generic-oclIsTypeOfBrakeHose1-3}{%
\ \ \isakeywordTWO{shows}\ {\isachardoublequoteopen}{\isasymexists}\ {\isasymtau}\ {\isacharcolon}{\kern0pt}{\isacharcolon}{\kern0pt}\ {\isasymAA}\ st{\isachardot}{\kern0pt}\isanewline}%
\SNIP{lemma:BrakeHose-allInstances-generic-oclIsTypeOfBrakeHose1-4}{%
\ \ \ \ \ \ \ \ \ \ \ \ {\isacharparenleft}{\kern0pt}{\isasymtau}\ {\isasymTurnstile}\ {\isacharparenleft}{\kern0pt}{\isacharparenleft}{\kern0pt}OclAllInstances{\isacharunderscore}{\kern0pt}generic\ pre{\isacharunderscore}{\kern0pt}post\ BrakeHose{\isacharparenright}{\kern0pt}\isanewline}%
\SNIP{lemma:BrakeHose-allInstances-generic-oclIsTypeOfBrakeHose1-5}{%
\ \ \ \ \ \ \ \ \ \ \ \ \ \ \ \ \ \ \ \ \ \ {\isacharminus}{\kern0pt}{\isachargreater}{\kern0pt}forAll\isactrlsub S\isactrlsub e\isactrlsub t{\isacharparenleft}{\kern0pt}X\ {\isacharbar}{\kern0pt}\ X\ {\isachardot}{\kern0pt}oclIsTypeOf{\isacharparenleft}{\kern0pt}BrakeHose{\isacharparenright}{\kern0pt}{\isacharparenright}{\kern0pt}{\isacharparenright}{\kern0pt}{\isacharparenright}{\kern0pt}{\isachardoublequoteclose}\isadelimproof
\endisadelimproof
\isanewline}%
\SNIP{lemma:BrakeHose-allInstances-generic-oclIsTypeOfBrakeHose1-6}{%
\isadelimproof
\ \ \endisadelimproof
\isatagproof
\isakeywordONE{unfolding}\isamarkupfalse%
\ OclAllInstances{\isacharunderscore}{\kern0pt}generic{\isacharunderscore}{\kern0pt}defined{\isacharbrackleft}{\kern0pt}simplified\ OclValid{\isacharunderscore}{\kern0pt}def{\isacharbrackright}{\kern0pt}\ UML{\isacharunderscore}{\kern0pt}Set{\isachardot}{\kern0pt}OclForall{\isacharunderscore}{\kern0pt}def%
\endisatagproof
\isanewline}%
\SNIP{lemma:BrakeHose-allInstances-generic-oclIsTypeOfBrakeHose1-7}{%
\isatagproof
\ \ \isakeywordONE{unfolding}\isamarkupfalse%
\ OclAllInstances{\isacharunderscore}{\kern0pt}generic{\isacharunderscore}{\kern0pt}def%
\endisatagproof
\isanewline}%
\SNIP{lemma:BrakeHose-allInstances-generic-oclIsTypeOfBrakeHose1-8}{%
\isatagproof
\ \ \isakeywordONE{apply}\isamarkupfalse%
{\isacharparenleft}{\kern0pt}rule{\isacharunderscore}{\kern0pt}tac\ x\ {\isacharequal}{\kern0pt}\ {\isasymtau}\isactrlsub {\isadigit{0}}\ \isakeywordTWO{in}\ exI{\isacharparenright}{\kern0pt}%
\endisatagproof
\isanewline}%
\SNIP{lemma:BrakeHose-allInstances-generic-oclIsTypeOfBrakeHose1-9}{%
\isatagproof
\ \ \isakeywordONE{unfolding}\isamarkupfalse%
\ {\isasymtau}\isactrlsub {\isadigit{0}}{\isacharunderscore}{\kern0pt}def\ OclValid{\isacharunderscore}{\kern0pt}def%
\endisatagproof
\isanewline}%
\SNIP{lemma:BrakeHose-allInstances-generic-oclIsTypeOfBrakeHose1-10}{%
\isatagproof
\ \ \isakeywordONE{apply}\isamarkupfalse%
{\isacharparenleft}{\kern0pt}subst\ {\isacharparenleft}{\kern0pt}{\isadigit{1}}\ {\isadigit{2}}\ {\isadigit{3}}{\isacharparenright}{\kern0pt}\ Abs{\isacharunderscore}{\kern0pt}Set\isactrlsub b\isactrlsub a\isactrlsub s\isactrlsub e{\isacharunderscore}{\kern0pt}inverse{\isacharparenright}{\kern0pt}%
\endisatagproof
\isanewline}%
\SNIP{lemma:BrakeHose-allInstances-generic-oclIsTypeOfBrakeHose1-11}{%
\isatagproof
\ \ \isakeywordONE{by}\isamarkupfalse%
\ simp{\isacharunderscore}{\kern0pt}all\endisatagproof
\isadelimproof
\endisadelimproof
}%
\SNIP{lemma:BrakeDisk-allInstances-generic-oclIsTypeOfBrakeDisk1-0}{%
\setisabellecontext{Brake{\isacharunderscore}{\kern0pt}System}%
\isakeywordONE{lemma}\isamarkupfalse%
\ BrakeDisk{\isacharunderscore}{\kern0pt}allInstances{\isacharunderscore}{\kern0pt}generic{\isacharunderscore}{\kern0pt}oclIsTypeOf\isactrlsub B\isactrlsub r\isactrlsub a\isactrlsub k\isactrlsub e\isactrlsub D\isactrlsub i\isactrlsub s\isactrlsub k{\isadigit{1}}{\isacharcolon}{\kern0pt}\isanewline}%
\SNIP{lemma:BrakeDisk-allInstances-generic-oclIsTypeOfBrakeDisk1-1}{%
\ \ \isakeywordTWO{fixes}\ pre{\isacharunderscore}{\kern0pt}post\ {\isacharcolon}{\kern0pt}{\isacharcolon}{\kern0pt}\ {\isachardoublequoteopen}{\isacharparenleft}{\kern0pt}{\isasymAA}{\isacharcomma}{\kern0pt}\ {\isasymAA}\ state{\isacharparenright}{\kern0pt}\ val{\isachardoublequoteclose}\isanewline}%
\SNIP{lemma:BrakeDisk-allInstances-generic-oclIsTypeOfBrakeDisk1-2}{%
\ \ \isakeywordTWO{assumes}\ {\isacharbrackleft}{\kern0pt}simp{\isacharbrackright}{\kern0pt}{\isacharcolon}{\kern0pt}\ {\isachardoublequoteopen}{\isasymAnd}\ x\ {\isacharcolon}{\kern0pt}{\isacharcolon}{\kern0pt}\ {\isasymAA}\ state{\isachardot}{\kern0pt}\ pre{\isacharunderscore}{\kern0pt}post\ {\isacharparenleft}{\kern0pt}x{\isacharcomma}{\kern0pt}\ x{\isacharparenright}{\kern0pt}\ {\isacharequal}{\kern0pt}\ x{\isachardoublequoteclose}\isanewline}%
\SNIP{lemma:BrakeDisk-allInstances-generic-oclIsTypeOfBrakeDisk1-3}{%
\ \ \isakeywordTWO{shows}\ {\isachardoublequoteopen}{\isasymexists}\ {\isasymtau}\ {\isacharcolon}{\kern0pt}{\isacharcolon}{\kern0pt}\ {\isasymAA}\ st{\isachardot}{\kern0pt}\isanewline}%
\SNIP{lemma:BrakeDisk-allInstances-generic-oclIsTypeOfBrakeDisk1-4}{%
\ \ \ \ \ \ \ \ \ \ \ \ {\isacharparenleft}{\kern0pt}{\isasymtau}\ {\isasymTurnstile}\ {\isacharparenleft}{\kern0pt}{\isacharparenleft}{\kern0pt}OclAllInstances{\isacharunderscore}{\kern0pt}generic\ pre{\isacharunderscore}{\kern0pt}post\ BrakeDisk{\isacharparenright}{\kern0pt}\isanewline}%
\SNIP{lemma:BrakeDisk-allInstances-generic-oclIsTypeOfBrakeDisk1-5}{%
\ \ \ \ \ \ \ \ \ \ \ \ \ \ \ \ \ \ \ \ \ \ {\isacharminus}{\kern0pt}{\isachargreater}{\kern0pt}forAll\isactrlsub S\isactrlsub e\isactrlsub t{\isacharparenleft}{\kern0pt}X\ {\isacharbar}{\kern0pt}\ X\ {\isachardot}{\kern0pt}oclIsTypeOf{\isacharparenleft}{\kern0pt}BrakeDisk{\isacharparenright}{\kern0pt}{\isacharparenright}{\kern0pt}{\isacharparenright}{\kern0pt}{\isacharparenright}{\kern0pt}{\isachardoublequoteclose}\isadelimproof
\endisadelimproof
\isanewline}%
\SNIP{lemma:BrakeDisk-allInstances-generic-oclIsTypeOfBrakeDisk1-6}{%
\isadelimproof
\ \ \endisadelimproof
\isatagproof
\isakeywordONE{unfolding}\isamarkupfalse%
\ OclAllInstances{\isacharunderscore}{\kern0pt}generic{\isacharunderscore}{\kern0pt}defined{\isacharbrackleft}{\kern0pt}simplified\ OclValid{\isacharunderscore}{\kern0pt}def{\isacharbrackright}{\kern0pt}\ UML{\isacharunderscore}{\kern0pt}Set{\isachardot}{\kern0pt}OclForall{\isacharunderscore}{\kern0pt}def%
\endisatagproof
\isanewline}%
\SNIP{lemma:BrakeDisk-allInstances-generic-oclIsTypeOfBrakeDisk1-7}{%
\isatagproof
\ \ \isakeywordONE{unfolding}\isamarkupfalse%
\ OclAllInstances{\isacharunderscore}{\kern0pt}generic{\isacharunderscore}{\kern0pt}def%
\endisatagproof
\isanewline}%
\SNIP{lemma:BrakeDisk-allInstances-generic-oclIsTypeOfBrakeDisk1-8}{%
\isatagproof
\ \ \isakeywordONE{apply}\isamarkupfalse%
{\isacharparenleft}{\kern0pt}rule{\isacharunderscore}{\kern0pt}tac\ x\ {\isacharequal}{\kern0pt}\ {\isasymtau}\isactrlsub {\isadigit{0}}\ \isakeywordTWO{in}\ exI{\isacharparenright}{\kern0pt}%
\endisatagproof
\isanewline}%
\SNIP{lemma:BrakeDisk-allInstances-generic-oclIsTypeOfBrakeDisk1-9}{%
\isatagproof
\ \ \isakeywordONE{unfolding}\isamarkupfalse%
\ {\isasymtau}\isactrlsub {\isadigit{0}}{\isacharunderscore}{\kern0pt}def\ OclValid{\isacharunderscore}{\kern0pt}def%
\endisatagproof
\isanewline}%
\SNIP{lemma:BrakeDisk-allInstances-generic-oclIsTypeOfBrakeDisk1-10}{%
\isatagproof
\ \ \isakeywordONE{apply}\isamarkupfalse%
{\isacharparenleft}{\kern0pt}subst\ {\isacharparenleft}{\kern0pt}{\isadigit{1}}\ {\isadigit{2}}\ {\isadigit{3}}{\isacharparenright}{\kern0pt}\ Abs{\isacharunderscore}{\kern0pt}Set\isactrlsub b\isactrlsub a\isactrlsub s\isactrlsub e{\isacharunderscore}{\kern0pt}inverse{\isacharparenright}{\kern0pt}%
\endisatagproof
\isanewline}%
\SNIP{lemma:BrakeDisk-allInstances-generic-oclIsTypeOfBrakeDisk1-11}{%
\isatagproof
\ \ \isakeywordONE{by}\isamarkupfalse%
\ simp{\isacharunderscore}{\kern0pt}all\endisatagproof
\isadelimproof
\endisadelimproof
}%
\SNIP{lemma:BrakePad-allInstances-generic-oclIsTypeOfBrakePad1-0}{%
\setisabellecontext{Brake{\isacharunderscore}{\kern0pt}System}%
\isakeywordONE{lemma}\isamarkupfalse%
\ BrakePad{\isacharunderscore}{\kern0pt}allInstances{\isacharunderscore}{\kern0pt}generic{\isacharunderscore}{\kern0pt}oclIsTypeOf\isactrlsub B\isactrlsub r\isactrlsub a\isactrlsub k\isactrlsub e\isactrlsub P\isactrlsub a\isactrlsub d{\isadigit{1}}{\isacharcolon}{\kern0pt}\isanewline}%
\SNIP{lemma:BrakePad-allInstances-generic-oclIsTypeOfBrakePad1-1}{%
\ \ \isakeywordTWO{fixes}\ pre{\isacharunderscore}{\kern0pt}post\ {\isacharcolon}{\kern0pt}{\isacharcolon}{\kern0pt}\ {\isachardoublequoteopen}{\isacharparenleft}{\kern0pt}{\isasymAA}{\isacharcomma}{\kern0pt}\ {\isasymAA}\ state{\isacharparenright}{\kern0pt}\ val{\isachardoublequoteclose}\isanewline}%
\SNIP{lemma:BrakePad-allInstances-generic-oclIsTypeOfBrakePad1-2}{%
\ \ \isakeywordTWO{assumes}\ {\isacharbrackleft}{\kern0pt}simp{\isacharbrackright}{\kern0pt}{\isacharcolon}{\kern0pt}\ {\isachardoublequoteopen}{\isasymAnd}\ x\ {\isacharcolon}{\kern0pt}{\isacharcolon}{\kern0pt}\ {\isasymAA}\ state{\isachardot}{\kern0pt}\ pre{\isacharunderscore}{\kern0pt}post\ {\isacharparenleft}{\kern0pt}x{\isacharcomma}{\kern0pt}\ x{\isacharparenright}{\kern0pt}\ {\isacharequal}{\kern0pt}\ x{\isachardoublequoteclose}\isanewline}%
\SNIP{lemma:BrakePad-allInstances-generic-oclIsTypeOfBrakePad1-3}{%
\ \ \isakeywordTWO{shows}\ {\isachardoublequoteopen}{\isasymexists}\ {\isasymtau}\ {\isacharcolon}{\kern0pt}{\isacharcolon}{\kern0pt}\ {\isasymAA}\ st{\isachardot}{\kern0pt}\isanewline}%
\SNIP{lemma:BrakePad-allInstances-generic-oclIsTypeOfBrakePad1-4}{%
\ \ \ \ \ \ \ \ \ \ \ \ {\isacharparenleft}{\kern0pt}{\isasymtau}\ {\isasymTurnstile}\ {\isacharparenleft}{\kern0pt}{\isacharparenleft}{\kern0pt}OclAllInstances{\isacharunderscore}{\kern0pt}generic\ pre{\isacharunderscore}{\kern0pt}post\ BrakePad{\isacharparenright}{\kern0pt}\isanewline}%
\SNIP{lemma:BrakePad-allInstances-generic-oclIsTypeOfBrakePad1-5}{%
\ \ \ \ \ \ \ \ \ \ \ \ \ \ \ \ \ \ \ \ \ \ {\isacharminus}{\kern0pt}{\isachargreater}{\kern0pt}forAll\isactrlsub S\isactrlsub e\isactrlsub t{\isacharparenleft}{\kern0pt}X\ {\isacharbar}{\kern0pt}\ X\ {\isachardot}{\kern0pt}oclIsTypeOf{\isacharparenleft}{\kern0pt}BrakePad{\isacharparenright}{\kern0pt}{\isacharparenright}{\kern0pt}{\isacharparenright}{\kern0pt}{\isacharparenright}{\kern0pt}{\isachardoublequoteclose}\isadelimproof
\endisadelimproof
\isanewline}%
\SNIP{lemma:BrakePad-allInstances-generic-oclIsTypeOfBrakePad1-6}{%
\isadelimproof
\ \ \endisadelimproof
\isatagproof
\isakeywordONE{unfolding}\isamarkupfalse%
\ OclAllInstances{\isacharunderscore}{\kern0pt}generic{\isacharunderscore}{\kern0pt}defined{\isacharbrackleft}{\kern0pt}simplified\ OclValid{\isacharunderscore}{\kern0pt}def{\isacharbrackright}{\kern0pt}\ UML{\isacharunderscore}{\kern0pt}Set{\isachardot}{\kern0pt}OclForall{\isacharunderscore}{\kern0pt}def%
\endisatagproof
\isanewline}%
\SNIP{lemma:BrakePad-allInstances-generic-oclIsTypeOfBrakePad1-7}{%
\isatagproof
\ \ \isakeywordONE{unfolding}\isamarkupfalse%
\ OclAllInstances{\isacharunderscore}{\kern0pt}generic{\isacharunderscore}{\kern0pt}def%
\endisatagproof
\isanewline}%
\SNIP{lemma:BrakePad-allInstances-generic-oclIsTypeOfBrakePad1-8}{%
\isatagproof
\ \ \isakeywordONE{apply}\isamarkupfalse%
{\isacharparenleft}{\kern0pt}rule{\isacharunderscore}{\kern0pt}tac\ x\ {\isacharequal}{\kern0pt}\ {\isasymtau}\isactrlsub {\isadigit{0}}\ \isakeywordTWO{in}\ exI{\isacharparenright}{\kern0pt}%
\endisatagproof
\isanewline}%
\SNIP{lemma:BrakePad-allInstances-generic-oclIsTypeOfBrakePad1-9}{%
\isatagproof
\ \ \isakeywordONE{unfolding}\isamarkupfalse%
\ {\isasymtau}\isactrlsub {\isadigit{0}}{\isacharunderscore}{\kern0pt}def\ OclValid{\isacharunderscore}{\kern0pt}def%
\endisatagproof
\isanewline}%
\SNIP{lemma:BrakePad-allInstances-generic-oclIsTypeOfBrakePad1-10}{%
\isatagproof
\ \ \isakeywordONE{apply}\isamarkupfalse%
{\isacharparenleft}{\kern0pt}subst\ {\isacharparenleft}{\kern0pt}{\isadigit{1}}\ {\isadigit{2}}\ {\isadigit{3}}{\isacharparenright}{\kern0pt}\ Abs{\isacharunderscore}{\kern0pt}Set\isactrlsub b\isactrlsub a\isactrlsub s\isactrlsub e{\isacharunderscore}{\kern0pt}inverse{\isacharparenright}{\kern0pt}%
\endisatagproof
\isanewline}%
\SNIP{lemma:BrakePad-allInstances-generic-oclIsTypeOfBrakePad1-11}{%
\isatagproof
\ \ \isakeywordONE{by}\isamarkupfalse%
\ simp{\isacharunderscore}{\kern0pt}all\endisatagproof
\isadelimproof
\endisadelimproof
}%
\SNIP{lemma:CAD-Model-allInstances-generic-oclIsTypeOfCAD-Model1-0}{%
\setisabellecontext{Brake{\isacharunderscore}{\kern0pt}System}%
\isakeywordONE{lemma}\isamarkupfalse%
\ CAD{\isacharunderscore}{\kern0pt}Model{\isacharunderscore}{\kern0pt}allInstances{\isacharunderscore}{\kern0pt}generic{\isacharunderscore}{\kern0pt}oclIsTypeOf\isactrlsub C\isactrlsub A\isactrlsub D\isactrlsub {\isacharunderscore}{\kern0pt}\isactrlsub M\isactrlsub o\isactrlsub d\isactrlsub e\isactrlsub l{\isadigit{1}}{\isacharcolon}{\kern0pt}\isanewline}%
\SNIP{lemma:CAD-Model-allInstances-generic-oclIsTypeOfCAD-Model1-1}{%
\ \ \isakeywordTWO{fixes}\ pre{\isacharunderscore}{\kern0pt}post\ {\isacharcolon}{\kern0pt}{\isacharcolon}{\kern0pt}\ {\isachardoublequoteopen}{\isacharparenleft}{\kern0pt}{\isasymAA}{\isacharcomma}{\kern0pt}\ {\isasymAA}\ state{\isacharparenright}{\kern0pt}\ val{\isachardoublequoteclose}\isanewline}%
\SNIP{lemma:CAD-Model-allInstances-generic-oclIsTypeOfCAD-Model1-2}{%
\ \ \isakeywordTWO{assumes}\ {\isacharbrackleft}{\kern0pt}simp{\isacharbrackright}{\kern0pt}{\isacharcolon}{\kern0pt}\ {\isachardoublequoteopen}{\isasymAnd}\ x\ {\isacharcolon}{\kern0pt}{\isacharcolon}{\kern0pt}\ {\isasymAA}\ state{\isachardot}{\kern0pt}\ pre{\isacharunderscore}{\kern0pt}post\ {\isacharparenleft}{\kern0pt}x{\isacharcomma}{\kern0pt}\ x{\isacharparenright}{\kern0pt}\ {\isacharequal}{\kern0pt}\ x{\isachardoublequoteclose}\isanewline}%
\SNIP{lemma:CAD-Model-allInstances-generic-oclIsTypeOfCAD-Model1-3}{%
\ \ \isakeywordTWO{shows}\ {\isachardoublequoteopen}{\isasymexists}\ {\isasymtau}\ {\isacharcolon}{\kern0pt}{\isacharcolon}{\kern0pt}\ {\isasymAA}\ st{\isachardot}{\kern0pt}\isanewline}%
\SNIP{lemma:CAD-Model-allInstances-generic-oclIsTypeOfCAD-Model1-4}{%
\ \ \ \ \ \ \ \ \ \ \ \ {\isacharparenleft}{\kern0pt}{\isasymtau}\ {\isasymTurnstile}\ {\isacharparenleft}{\kern0pt}{\isacharparenleft}{\kern0pt}OclAllInstances{\isacharunderscore}{\kern0pt}generic\ pre{\isacharunderscore}{\kern0pt}post\ CAD{\isacharunderscore}{\kern0pt}Model{\isacharparenright}{\kern0pt}\isanewline}%
\SNIP{lemma:CAD-Model-allInstances-generic-oclIsTypeOfCAD-Model1-5}{%
\ \ \ \ \ \ \ \ \ \ \ \ \ \ \ \ \ \ \ \ \ \ {\isacharminus}{\kern0pt}{\isachargreater}{\kern0pt}forAll\isactrlsub S\isactrlsub e\isactrlsub t{\isacharparenleft}{\kern0pt}X\ {\isacharbar}{\kern0pt}\ X\ {\isachardot}{\kern0pt}oclIsTypeOf{\isacharparenleft}{\kern0pt}CAD{\isacharunderscore}{\kern0pt}Model{\isacharparenright}{\kern0pt}{\isacharparenright}{\kern0pt}{\isacharparenright}{\kern0pt}{\isacharparenright}{\kern0pt}{\isachardoublequoteclose}\isadelimproof
\endisadelimproof
\isanewline}%
\SNIP{lemma:CAD-Model-allInstances-generic-oclIsTypeOfCAD-Model1-6}{%
\isadelimproof
\ \ \endisadelimproof
\isatagproof
\isakeywordONE{unfolding}\isamarkupfalse%
\ OclAllInstances{\isacharunderscore}{\kern0pt}generic{\isacharunderscore}{\kern0pt}defined{\isacharbrackleft}{\kern0pt}simplified\ OclValid{\isacharunderscore}{\kern0pt}def{\isacharbrackright}{\kern0pt}\ UML{\isacharunderscore}{\kern0pt}Set{\isachardot}{\kern0pt}OclForall{\isacharunderscore}{\kern0pt}def%
\endisatagproof
\isanewline}%
\SNIP{lemma:CAD-Model-allInstances-generic-oclIsTypeOfCAD-Model1-7}{%
\isatagproof
\ \ \isakeywordONE{unfolding}\isamarkupfalse%
\ OclAllInstances{\isacharunderscore}{\kern0pt}generic{\isacharunderscore}{\kern0pt}def%
\endisatagproof
\isanewline}%
\SNIP{lemma:CAD-Model-allInstances-generic-oclIsTypeOfCAD-Model1-8}{%
\isatagproof
\ \ \isakeywordONE{apply}\isamarkupfalse%
{\isacharparenleft}{\kern0pt}rule{\isacharunderscore}{\kern0pt}tac\ x\ {\isacharequal}{\kern0pt}\ {\isasymtau}\isactrlsub {\isadigit{0}}\ \isakeywordTWO{in}\ exI{\isacharparenright}{\kern0pt}%
\endisatagproof
\isanewline}%
\SNIP{lemma:CAD-Model-allInstances-generic-oclIsTypeOfCAD-Model1-9}{%
\isatagproof
\ \ \isakeywordONE{unfolding}\isamarkupfalse%
\ {\isasymtau}\isactrlsub {\isadigit{0}}{\isacharunderscore}{\kern0pt}def\ OclValid{\isacharunderscore}{\kern0pt}def%
\endisatagproof
\isanewline}%
\SNIP{lemma:CAD-Model-allInstances-generic-oclIsTypeOfCAD-Model1-10}{%
\isatagproof
\ \ \isakeywordONE{apply}\isamarkupfalse%
{\isacharparenleft}{\kern0pt}subst\ {\isacharparenleft}{\kern0pt}{\isadigit{1}}\ {\isadigit{2}}\ {\isadigit{3}}{\isacharparenright}{\kern0pt}\ Abs{\isacharunderscore}{\kern0pt}Set\isactrlsub b\isactrlsub a\isactrlsub s\isactrlsub e{\isacharunderscore}{\kern0pt}inverse{\isacharparenright}{\kern0pt}%
\endisatagproof
\isanewline}%
\SNIP{lemma:CAD-Model-allInstances-generic-oclIsTypeOfCAD-Model1-11}{%
\isatagproof
\ \ \isakeywordONE{by}\isamarkupfalse%
\ simp{\isacharunderscore}{\kern0pt}all\endisatagproof
\isadelimproof
\endisadelimproof
}%
\SNIP{lemma:Namespace-allInstances-generic-oclIsTypeOfNamespace1-0}{%
\setisabellecontext{Brake{\isacharunderscore}{\kern0pt}System}%
\isakeywordONE{lemma}\isamarkupfalse%
\ Namespace{\isacharunderscore}{\kern0pt}allInstances{\isacharunderscore}{\kern0pt}generic{\isacharunderscore}{\kern0pt}oclIsTypeOf\isactrlsub N\isactrlsub a\isactrlsub m\isactrlsub e\isactrlsub s\isactrlsub p\isactrlsub a\isactrlsub c\isactrlsub e{\isadigit{1}}{\isacharcolon}{\kern0pt}\isanewline}%
\SNIP{lemma:Namespace-allInstances-generic-oclIsTypeOfNamespace1-1}{%
\ \ \isakeywordTWO{fixes}\ pre{\isacharunderscore}{\kern0pt}post\ {\isacharcolon}{\kern0pt}{\isacharcolon}{\kern0pt}\ {\isachardoublequoteopen}{\isacharparenleft}{\kern0pt}{\isasymAA}{\isacharcomma}{\kern0pt}\ {\isasymAA}\ state{\isacharparenright}{\kern0pt}\ val{\isachardoublequoteclose}\isanewline}%
\SNIP{lemma:Namespace-allInstances-generic-oclIsTypeOfNamespace1-2}{%
\ \ \isakeywordTWO{assumes}\ {\isacharbrackleft}{\kern0pt}simp{\isacharbrackright}{\kern0pt}{\isacharcolon}{\kern0pt}\ {\isachardoublequoteopen}{\isasymAnd}\ x\ {\isacharcolon}{\kern0pt}{\isacharcolon}{\kern0pt}\ {\isasymAA}\ state{\isachardot}{\kern0pt}\ pre{\isacharunderscore}{\kern0pt}post\ {\isacharparenleft}{\kern0pt}x{\isacharcomma}{\kern0pt}\ x{\isacharparenright}{\kern0pt}\ {\isacharequal}{\kern0pt}\ x{\isachardoublequoteclose}\isanewline}%
\SNIP{lemma:Namespace-allInstances-generic-oclIsTypeOfNamespace1-3}{%
\ \ \isakeywordTWO{shows}\ {\isachardoublequoteopen}{\isasymexists}\ {\isasymtau}\ {\isacharcolon}{\kern0pt}{\isacharcolon}{\kern0pt}\ {\isasymAA}\ st{\isachardot}{\kern0pt}\isanewline}%
\SNIP{lemma:Namespace-allInstances-generic-oclIsTypeOfNamespace1-4}{%
\ \ \ \ \ \ \ \ \ \ \ \ {\isacharparenleft}{\kern0pt}{\isasymtau}\ {\isasymTurnstile}\ {\isacharparenleft}{\kern0pt}{\isacharparenleft}{\kern0pt}OclAllInstances{\isacharunderscore}{\kern0pt}generic\ pre{\isacharunderscore}{\kern0pt}post\ Namespace{\isacharparenright}{\kern0pt}\isanewline}%
\SNIP{lemma:Namespace-allInstances-generic-oclIsTypeOfNamespace1-5}{%
\ \ \ \ \ \ \ \ \ \ \ \ \ \ \ \ \ \ \ \ \ \ {\isacharminus}{\kern0pt}{\isachargreater}{\kern0pt}forAll\isactrlsub S\isactrlsub e\isactrlsub t{\isacharparenleft}{\kern0pt}X\ {\isacharbar}{\kern0pt}\ X\ {\isachardot}{\kern0pt}oclIsTypeOf{\isacharparenleft}{\kern0pt}Namespace{\isacharparenright}{\kern0pt}{\isacharparenright}{\kern0pt}{\isacharparenright}{\kern0pt}{\isacharparenright}{\kern0pt}{\isachardoublequoteclose}\isadelimproof
\endisadelimproof
\isanewline}%
\SNIP{lemma:Namespace-allInstances-generic-oclIsTypeOfNamespace1-6}{%
\isadelimproof
\ \ \endisadelimproof
\isatagproof
\isakeywordONE{unfolding}\isamarkupfalse%
\ OclAllInstances{\isacharunderscore}{\kern0pt}generic{\isacharunderscore}{\kern0pt}defined{\isacharbrackleft}{\kern0pt}simplified\ OclValid{\isacharunderscore}{\kern0pt}def{\isacharbrackright}{\kern0pt}\ UML{\isacharunderscore}{\kern0pt}Set{\isachardot}{\kern0pt}OclForall{\isacharunderscore}{\kern0pt}def%
\endisatagproof
\isanewline}%
\SNIP{lemma:Namespace-allInstances-generic-oclIsTypeOfNamespace1-7}{%
\isatagproof
\ \ \isakeywordONE{unfolding}\isamarkupfalse%
\ OclAllInstances{\isacharunderscore}{\kern0pt}generic{\isacharunderscore}{\kern0pt}def%
\endisatagproof
\isanewline}%
\SNIP{lemma:Namespace-allInstances-generic-oclIsTypeOfNamespace1-8}{%
\isatagproof
\ \ \isakeywordONE{apply}\isamarkupfalse%
{\isacharparenleft}{\kern0pt}rule{\isacharunderscore}{\kern0pt}tac\ x\ {\isacharequal}{\kern0pt}\ {\isasymtau}\isactrlsub {\isadigit{0}}\ \isakeywordTWO{in}\ exI{\isacharparenright}{\kern0pt}%
\endisatagproof
\isanewline}%
\SNIP{lemma:Namespace-allInstances-generic-oclIsTypeOfNamespace1-9}{%
\isatagproof
\ \ \isakeywordONE{unfolding}\isamarkupfalse%
\ {\isasymtau}\isactrlsub {\isadigit{0}}{\isacharunderscore}{\kern0pt}def\ OclValid{\isacharunderscore}{\kern0pt}def%
\endisatagproof
\isanewline}%
\SNIP{lemma:Namespace-allInstances-generic-oclIsTypeOfNamespace1-10}{%
\isatagproof
\ \ \isakeywordONE{apply}\isamarkupfalse%
{\isacharparenleft}{\kern0pt}subst\ {\isacharparenleft}{\kern0pt}{\isadigit{1}}\ {\isadigit{2}}\ {\isadigit{3}}{\isacharparenright}{\kern0pt}\ Abs{\isacharunderscore}{\kern0pt}Set\isactrlsub b\isactrlsub a\isactrlsub s\isactrlsub e{\isacharunderscore}{\kern0pt}inverse{\isacharparenright}{\kern0pt}%
\endisatagproof
\isanewline}%
\SNIP{lemma:Namespace-allInstances-generic-oclIsTypeOfNamespace1-11}{%
\isatagproof
\ \ \isakeywordONE{by}\isamarkupfalse%
\ simp{\isacharunderscore}{\kern0pt}all\endisatagproof
\isadelimproof
\endisadelimproof
}%
\SNIP{lemma:Parameter-allInstances-generic-oclIsTypeOfParameter1-0}{%
\setisabellecontext{Brake{\isacharunderscore}{\kern0pt}System}%
\isakeywordONE{lemma}\isamarkupfalse%
\ Parameter{\isacharunderscore}{\kern0pt}allInstances{\isacharunderscore}{\kern0pt}generic{\isacharunderscore}{\kern0pt}oclIsTypeOf\isactrlsub P\isactrlsub a\isactrlsub r\isactrlsub a\isactrlsub m\isactrlsub e\isactrlsub t\isactrlsub e\isactrlsub r{\isadigit{1}}{\isacharcolon}{\kern0pt}\isanewline}%
\SNIP{lemma:Parameter-allInstances-generic-oclIsTypeOfParameter1-1}{%
\ \ \isakeywordTWO{fixes}\ pre{\isacharunderscore}{\kern0pt}post\ {\isacharcolon}{\kern0pt}{\isacharcolon}{\kern0pt}\ {\isachardoublequoteopen}{\isacharparenleft}{\kern0pt}{\isasymAA}{\isacharcomma}{\kern0pt}\ {\isasymAA}\ state{\isacharparenright}{\kern0pt}\ val{\isachardoublequoteclose}\isanewline}%
\SNIP{lemma:Parameter-allInstances-generic-oclIsTypeOfParameter1-2}{%
\ \ \isakeywordTWO{assumes}\ {\isacharbrackleft}{\kern0pt}simp{\isacharbrackright}{\kern0pt}{\isacharcolon}{\kern0pt}\ {\isachardoublequoteopen}{\isasymAnd}\ x\ {\isacharcolon}{\kern0pt}{\isacharcolon}{\kern0pt}\ {\isasymAA}\ state{\isachardot}{\kern0pt}\ pre{\isacharunderscore}{\kern0pt}post\ {\isacharparenleft}{\kern0pt}x{\isacharcomma}{\kern0pt}\ x{\isacharparenright}{\kern0pt}\ {\isacharequal}{\kern0pt}\ x{\isachardoublequoteclose}\isanewline}%
\SNIP{lemma:Parameter-allInstances-generic-oclIsTypeOfParameter1-3}{%
\ \ \isakeywordTWO{shows}\ {\isachardoublequoteopen}{\isasymexists}\ {\isasymtau}\ {\isacharcolon}{\kern0pt}{\isacharcolon}{\kern0pt}\ {\isasymAA}\ st{\isachardot}{\kern0pt}\isanewline}%
\SNIP{lemma:Parameter-allInstances-generic-oclIsTypeOfParameter1-4}{%
\ \ \ \ \ \ \ \ \ \ \ \ {\isacharparenleft}{\kern0pt}{\isasymtau}\ {\isasymTurnstile}\ {\isacharparenleft}{\kern0pt}{\isacharparenleft}{\kern0pt}OclAllInstances{\isacharunderscore}{\kern0pt}generic\ pre{\isacharunderscore}{\kern0pt}post\ Parameter{\isacharparenright}{\kern0pt}\isanewline}%
\SNIP{lemma:Parameter-allInstances-generic-oclIsTypeOfParameter1-5}{%
\ \ \ \ \ \ \ \ \ \ \ \ \ \ \ \ \ \ \ \ \ \ {\isacharminus}{\kern0pt}{\isachargreater}{\kern0pt}forAll\isactrlsub S\isactrlsub e\isactrlsub t{\isacharparenleft}{\kern0pt}X\ {\isacharbar}{\kern0pt}\ X\ {\isachardot}{\kern0pt}oclIsTypeOf{\isacharparenleft}{\kern0pt}Parameter{\isacharparenright}{\kern0pt}{\isacharparenright}{\kern0pt}{\isacharparenright}{\kern0pt}{\isacharparenright}{\kern0pt}{\isachardoublequoteclose}\isadelimproof
\endisadelimproof
\isanewline}%
\SNIP{lemma:Parameter-allInstances-generic-oclIsTypeOfParameter1-6}{%
\isadelimproof
\ \ \endisadelimproof
\isatagproof
\isakeywordONE{unfolding}\isamarkupfalse%
\ OclAllInstances{\isacharunderscore}{\kern0pt}generic{\isacharunderscore}{\kern0pt}defined{\isacharbrackleft}{\kern0pt}simplified\ OclValid{\isacharunderscore}{\kern0pt}def{\isacharbrackright}{\kern0pt}\ UML{\isacharunderscore}{\kern0pt}Set{\isachardot}{\kern0pt}OclForall{\isacharunderscore}{\kern0pt}def%
\endisatagproof
\isanewline}%
\SNIP{lemma:Parameter-allInstances-generic-oclIsTypeOfParameter1-7}{%
\isatagproof
\ \ \isakeywordONE{unfolding}\isamarkupfalse%
\ OclAllInstances{\isacharunderscore}{\kern0pt}generic{\isacharunderscore}{\kern0pt}def%
\endisatagproof
\isanewline}%
\SNIP{lemma:Parameter-allInstances-generic-oclIsTypeOfParameter1-8}{%
\isatagproof
\ \ \isakeywordONE{apply}\isamarkupfalse%
{\isacharparenleft}{\kern0pt}rule{\isacharunderscore}{\kern0pt}tac\ x\ {\isacharequal}{\kern0pt}\ {\isasymtau}\isactrlsub {\isadigit{0}}\ \isakeywordTWO{in}\ exI{\isacharparenright}{\kern0pt}%
\endisatagproof
\isanewline}%
\SNIP{lemma:Parameter-allInstances-generic-oclIsTypeOfParameter1-9}{%
\isatagproof
\ \ \isakeywordONE{unfolding}\isamarkupfalse%
\ {\isasymtau}\isactrlsub {\isadigit{0}}{\isacharunderscore}{\kern0pt}def\ OclValid{\isacharunderscore}{\kern0pt}def%
\endisatagproof
\isanewline}%
\SNIP{lemma:Parameter-allInstances-generic-oclIsTypeOfParameter1-10}{%
\isatagproof
\ \ \isakeywordONE{apply}\isamarkupfalse%
{\isacharparenleft}{\kern0pt}subst\ {\isacharparenleft}{\kern0pt}{\isadigit{1}}\ {\isadigit{2}}\ {\isadigit{3}}{\isacharparenright}{\kern0pt}\ Abs{\isacharunderscore}{\kern0pt}Set\isactrlsub b\isactrlsub a\isactrlsub s\isactrlsub e{\isacharunderscore}{\kern0pt}inverse{\isacharparenright}{\kern0pt}%
\endisatagproof
\isanewline}%
\SNIP{lemma:Parameter-allInstances-generic-oclIsTypeOfParameter1-11}{%
\isatagproof
\ \ \isakeywordONE{by}\isamarkupfalse%
\ simp{\isacharunderscore}{\kern0pt}all\endisatagproof
\isadelimproof
\endisadelimproof
}%
\SNIP{lemma:NumericParameter-allInstances-generic-oclIsTypeOfNumericParameter1-0}{%
\setisabellecontext{Brake{\isacharunderscore}{\kern0pt}System}%
\isakeywordONE{lemma}\isamarkupfalse%
\ NumericParameter{\isacharunderscore}{\kern0pt}allInstances{\isacharunderscore}{\kern0pt}generic{\isacharunderscore}{\kern0pt}oclIsTypeOf\isactrlsub N\isactrlsub u\isactrlsub m\isactrlsub e\isactrlsub r\isactrlsub i\isactrlsub c\isactrlsub P\isactrlsub a\isactrlsub r\isactrlsub a\isactrlsub m\isactrlsub e\isactrlsub t\isactrlsub e\isactrlsub r{\isadigit{1}}{\isacharcolon}{\kern0pt}\isanewline}%
\SNIP{lemma:NumericParameter-allInstances-generic-oclIsTypeOfNumericParameter1-1}{%
\ \ \isakeywordTWO{fixes}\ pre{\isacharunderscore}{\kern0pt}post\ {\isacharcolon}{\kern0pt}{\isacharcolon}{\kern0pt}\ {\isachardoublequoteopen}{\isacharparenleft}{\kern0pt}{\isasymAA}{\isacharcomma}{\kern0pt}\ {\isasymAA}\ state{\isacharparenright}{\kern0pt}\ val{\isachardoublequoteclose}\isanewline}%
\SNIP{lemma:NumericParameter-allInstances-generic-oclIsTypeOfNumericParameter1-2}{%
\ \ \isakeywordTWO{assumes}\ {\isacharbrackleft}{\kern0pt}simp{\isacharbrackright}{\kern0pt}{\isacharcolon}{\kern0pt}\ {\isachardoublequoteopen}{\isasymAnd}\ x\ {\isacharcolon}{\kern0pt}{\isacharcolon}{\kern0pt}\ {\isasymAA}\ state{\isachardot}{\kern0pt}\ pre{\isacharunderscore}{\kern0pt}post\ {\isacharparenleft}{\kern0pt}x{\isacharcomma}{\kern0pt}\ x{\isacharparenright}{\kern0pt}\ {\isacharequal}{\kern0pt}\ x{\isachardoublequoteclose}\isanewline}%
\SNIP{lemma:NumericParameter-allInstances-generic-oclIsTypeOfNumericParameter1-3}{%
\ \ \isakeywordTWO{shows}\ {\isachardoublequoteopen}{\isasymexists}\ {\isasymtau}\ {\isacharcolon}{\kern0pt}{\isacharcolon}{\kern0pt}\ {\isasymAA}\ st{\isachardot}{\kern0pt}\isanewline}%
\SNIP{lemma:NumericParameter-allInstances-generic-oclIsTypeOfNumericParameter1-4}{%
\ \ \ \ \ \ \ \ \ \ \ \ {\isacharparenleft}{\kern0pt}{\isasymtau}\ {\isasymTurnstile}\ {\isacharparenleft}{\kern0pt}{\isacharparenleft}{\kern0pt}OclAllInstances{\isacharunderscore}{\kern0pt}generic\ pre{\isacharunderscore}{\kern0pt}post\ NumericParameter{\isacharparenright}{\kern0pt}\isanewline}%
\SNIP{lemma:NumericParameter-allInstances-generic-oclIsTypeOfNumericParameter1-5}{%
\ \ \ \ \ \ \ \ \ \ \ \ \ \ \ \ \ \ \ \ \ \ {\isacharminus}{\kern0pt}{\isachargreater}{\kern0pt}forAll\isactrlsub S\isactrlsub e\isactrlsub t{\isacharparenleft}{\kern0pt}X\ {\isacharbar}{\kern0pt}\ X\ {\isachardot}{\kern0pt}oclIsTypeOf{\isacharparenleft}{\kern0pt}NumericParameter{\isacharparenright}{\kern0pt}{\isacharparenright}{\kern0pt}{\isacharparenright}{\kern0pt}{\isacharparenright}{\kern0pt}{\isachardoublequoteclose}\isadelimproof
\endisadelimproof
\isanewline}%
\SNIP{lemma:NumericParameter-allInstances-generic-oclIsTypeOfNumericParameter1-6}{%
\isadelimproof
\ \ \endisadelimproof
\isatagproof
\isakeywordONE{unfolding}\isamarkupfalse%
\ OclAllInstances{\isacharunderscore}{\kern0pt}generic{\isacharunderscore}{\kern0pt}defined{\isacharbrackleft}{\kern0pt}simplified\ OclValid{\isacharunderscore}{\kern0pt}def{\isacharbrackright}{\kern0pt}\ UML{\isacharunderscore}{\kern0pt}Set{\isachardot}{\kern0pt}OclForall{\isacharunderscore}{\kern0pt}def%
\endisatagproof
\isanewline}%
\SNIP{lemma:NumericParameter-allInstances-generic-oclIsTypeOfNumericParameter1-7}{%
\isatagproof
\ \ \isakeywordONE{unfolding}\isamarkupfalse%
\ OclAllInstances{\isacharunderscore}{\kern0pt}generic{\isacharunderscore}{\kern0pt}def%
\endisatagproof
\isanewline}%
\SNIP{lemma:NumericParameter-allInstances-generic-oclIsTypeOfNumericParameter1-8}{%
\isatagproof
\ \ \isakeywordONE{apply}\isamarkupfalse%
{\isacharparenleft}{\kern0pt}rule{\isacharunderscore}{\kern0pt}tac\ x\ {\isacharequal}{\kern0pt}\ {\isasymtau}\isactrlsub {\isadigit{0}}\ \isakeywordTWO{in}\ exI{\isacharparenright}{\kern0pt}%
\endisatagproof
\isanewline}%
\SNIP{lemma:NumericParameter-allInstances-generic-oclIsTypeOfNumericParameter1-9}{%
\isatagproof
\ \ \isakeywordONE{unfolding}\isamarkupfalse%
\ {\isasymtau}\isactrlsub {\isadigit{0}}{\isacharunderscore}{\kern0pt}def\ OclValid{\isacharunderscore}{\kern0pt}def%
\endisatagproof
\isanewline}%
\SNIP{lemma:NumericParameter-allInstances-generic-oclIsTypeOfNumericParameter1-10}{%
\isatagproof
\ \ \isakeywordONE{apply}\isamarkupfalse%
{\isacharparenleft}{\kern0pt}subst\ {\isacharparenleft}{\kern0pt}{\isadigit{1}}\ {\isadigit{2}}\ {\isadigit{3}}{\isacharparenright}{\kern0pt}\ Abs{\isacharunderscore}{\kern0pt}Set\isactrlsub b\isactrlsub a\isactrlsub s\isactrlsub e{\isacharunderscore}{\kern0pt}inverse{\isacharparenright}{\kern0pt}%
\endisatagproof
\isanewline}%
\SNIP{lemma:NumericParameter-allInstances-generic-oclIsTypeOfNumericParameter1-11}{%
\isatagproof
\ \ \isakeywordONE{by}\isamarkupfalse%
\ simp{\isacharunderscore}{\kern0pt}all\endisatagproof
\isadelimproof
\endisadelimproof
}%
\SNIP{lemma:StringParameter-allInstances-generic-oclIsTypeOfStringParameter1-0}{%
\setisabellecontext{Brake{\isacharunderscore}{\kern0pt}System}%
\isakeywordONE{lemma}\isamarkupfalse%
\ StringParameter{\isacharunderscore}{\kern0pt}allInstances{\isacharunderscore}{\kern0pt}generic{\isacharunderscore}{\kern0pt}oclIsTypeOf\isactrlsub S\isactrlsub t\isactrlsub r\isactrlsub i\isactrlsub n\isactrlsub g\isactrlsub P\isactrlsub a\isactrlsub r\isactrlsub a\isactrlsub m\isactrlsub e\isactrlsub t\isactrlsub e\isactrlsub r{\isadigit{1}}{\isacharcolon}{\kern0pt}\isanewline}%
\SNIP{lemma:StringParameter-allInstances-generic-oclIsTypeOfStringParameter1-1}{%
\ \ \isakeywordTWO{fixes}\ pre{\isacharunderscore}{\kern0pt}post\ {\isacharcolon}{\kern0pt}{\isacharcolon}{\kern0pt}\ {\isachardoublequoteopen}{\isacharparenleft}{\kern0pt}{\isasymAA}{\isacharcomma}{\kern0pt}\ {\isasymAA}\ state{\isacharparenright}{\kern0pt}\ val{\isachardoublequoteclose}\isanewline}%
\SNIP{lemma:StringParameter-allInstances-generic-oclIsTypeOfStringParameter1-2}{%
\ \ \isakeywordTWO{assumes}\ {\isacharbrackleft}{\kern0pt}simp{\isacharbrackright}{\kern0pt}{\isacharcolon}{\kern0pt}\ {\isachardoublequoteopen}{\isasymAnd}\ x\ {\isacharcolon}{\kern0pt}{\isacharcolon}{\kern0pt}\ {\isasymAA}\ state{\isachardot}{\kern0pt}\ pre{\isacharunderscore}{\kern0pt}post\ {\isacharparenleft}{\kern0pt}x{\isacharcomma}{\kern0pt}\ x{\isacharparenright}{\kern0pt}\ {\isacharequal}{\kern0pt}\ x{\isachardoublequoteclose}\isanewline}%
\SNIP{lemma:StringParameter-allInstances-generic-oclIsTypeOfStringParameter1-3}{%
\ \ \isakeywordTWO{shows}\ {\isachardoublequoteopen}{\isasymexists}\ {\isasymtau}\ {\isacharcolon}{\kern0pt}{\isacharcolon}{\kern0pt}\ {\isasymAA}\ st{\isachardot}{\kern0pt}\isanewline}%
\SNIP{lemma:StringParameter-allInstances-generic-oclIsTypeOfStringParameter1-4}{%
\ \ \ \ \ \ \ \ \ \ \ \ {\isacharparenleft}{\kern0pt}{\isasymtau}\ {\isasymTurnstile}\ {\isacharparenleft}{\kern0pt}{\isacharparenleft}{\kern0pt}OclAllInstances{\isacharunderscore}{\kern0pt}generic\ pre{\isacharunderscore}{\kern0pt}post\ StringParameter{\isacharparenright}{\kern0pt}\isanewline}%
\SNIP{lemma:StringParameter-allInstances-generic-oclIsTypeOfStringParameter1-5}{%
\ \ \ \ \ \ \ \ \ \ \ \ \ \ \ \ \ \ \ \ \ \ {\isacharminus}{\kern0pt}{\isachargreater}{\kern0pt}forAll\isactrlsub S\isactrlsub e\isactrlsub t{\isacharparenleft}{\kern0pt}X\ {\isacharbar}{\kern0pt}\ X\ {\isachardot}{\kern0pt}oclIsTypeOf{\isacharparenleft}{\kern0pt}StringParameter{\isacharparenright}{\kern0pt}{\isacharparenright}{\kern0pt}{\isacharparenright}{\kern0pt}{\isacharparenright}{\kern0pt}{\isachardoublequoteclose}\isadelimproof
\endisadelimproof
\isanewline}%
\SNIP{lemma:StringParameter-allInstances-generic-oclIsTypeOfStringParameter1-6}{%
\isadelimproof
\ \ \endisadelimproof
\isatagproof
\isakeywordONE{unfolding}\isamarkupfalse%
\ OclAllInstances{\isacharunderscore}{\kern0pt}generic{\isacharunderscore}{\kern0pt}defined{\isacharbrackleft}{\kern0pt}simplified\ OclValid{\isacharunderscore}{\kern0pt}def{\isacharbrackright}{\kern0pt}\ UML{\isacharunderscore}{\kern0pt}Set{\isachardot}{\kern0pt}OclForall{\isacharunderscore}{\kern0pt}def%
\endisatagproof
\isanewline}%
\SNIP{lemma:StringParameter-allInstances-generic-oclIsTypeOfStringParameter1-7}{%
\isatagproof
\ \ \isakeywordONE{unfolding}\isamarkupfalse%
\ OclAllInstances{\isacharunderscore}{\kern0pt}generic{\isacharunderscore}{\kern0pt}def%
\endisatagproof
\isanewline}%
\SNIP{lemma:StringParameter-allInstances-generic-oclIsTypeOfStringParameter1-8}{%
\isatagproof
\ \ \isakeywordONE{apply}\isamarkupfalse%
{\isacharparenleft}{\kern0pt}rule{\isacharunderscore}{\kern0pt}tac\ x\ {\isacharequal}{\kern0pt}\ {\isasymtau}\isactrlsub {\isadigit{0}}\ \isakeywordTWO{in}\ exI{\isacharparenright}{\kern0pt}%
\endisatagproof
\isanewline}%
\SNIP{lemma:StringParameter-allInstances-generic-oclIsTypeOfStringParameter1-9}{%
\isatagproof
\ \ \isakeywordONE{unfolding}\isamarkupfalse%
\ {\isasymtau}\isactrlsub {\isadigit{0}}{\isacharunderscore}{\kern0pt}def\ OclValid{\isacharunderscore}{\kern0pt}def%
\endisatagproof
\isanewline}%
\SNIP{lemma:StringParameter-allInstances-generic-oclIsTypeOfStringParameter1-10}{%
\isatagproof
\ \ \isakeywordONE{apply}\isamarkupfalse%
{\isacharparenleft}{\kern0pt}subst\ {\isacharparenleft}{\kern0pt}{\isadigit{1}}\ {\isadigit{2}}\ {\isadigit{3}}{\isacharparenright}{\kern0pt}\ Abs{\isacharunderscore}{\kern0pt}Set\isactrlsub b\isactrlsub a\isactrlsub s\isactrlsub e{\isacharunderscore}{\kern0pt}inverse{\isacharparenright}{\kern0pt}%
\endisatagproof
\isanewline}%
\SNIP{lemma:StringParameter-allInstances-generic-oclIsTypeOfStringParameter1-11}{%
\isatagproof
\ \ \isakeywordONE{by}\isamarkupfalse%
\ simp{\isacharunderscore}{\kern0pt}all\endisatagproof
\isadelimproof
\endisadelimproof
}%
\SNIP{lemma:BooleanParameter-allInstances-generic-oclIsTypeOfBooleanParameter1-0}{%
\setisabellecontext{Brake{\isacharunderscore}{\kern0pt}System}%
\isakeywordONE{lemma}\isamarkupfalse%
\ BooleanParameter{\isacharunderscore}{\kern0pt}allInstances{\isacharunderscore}{\kern0pt}generic{\isacharunderscore}{\kern0pt}oclIsTypeOf\isactrlsub B\isactrlsub o\isactrlsub o\isactrlsub l\isactrlsub e\isactrlsub a\isactrlsub n\isactrlsub P\isactrlsub a\isactrlsub r\isactrlsub a\isactrlsub m\isactrlsub e\isactrlsub t\isactrlsub e\isactrlsub r{\isadigit{1}}{\isacharcolon}{\kern0pt}\isanewline}%
\SNIP{lemma:BooleanParameter-allInstances-generic-oclIsTypeOfBooleanParameter1-1}{%
\ \ \isakeywordTWO{fixes}\ pre{\isacharunderscore}{\kern0pt}post\ {\isacharcolon}{\kern0pt}{\isacharcolon}{\kern0pt}\ {\isachardoublequoteopen}{\isacharparenleft}{\kern0pt}{\isasymAA}{\isacharcomma}{\kern0pt}\ {\isasymAA}\ state{\isacharparenright}{\kern0pt}\ val{\isachardoublequoteclose}\isanewline}%
\SNIP{lemma:BooleanParameter-allInstances-generic-oclIsTypeOfBooleanParameter1-2}{%
\ \ \isakeywordTWO{assumes}\ {\isacharbrackleft}{\kern0pt}simp{\isacharbrackright}{\kern0pt}{\isacharcolon}{\kern0pt}\ {\isachardoublequoteopen}{\isasymAnd}\ x\ {\isacharcolon}{\kern0pt}{\isacharcolon}{\kern0pt}\ {\isasymAA}\ state{\isachardot}{\kern0pt}\ pre{\isacharunderscore}{\kern0pt}post\ {\isacharparenleft}{\kern0pt}x{\isacharcomma}{\kern0pt}\ x{\isacharparenright}{\kern0pt}\ {\isacharequal}{\kern0pt}\ x{\isachardoublequoteclose}\isanewline}%
\SNIP{lemma:BooleanParameter-allInstances-generic-oclIsTypeOfBooleanParameter1-3}{%
\ \ \isakeywordTWO{shows}\ {\isachardoublequoteopen}{\isasymexists}\ {\isasymtau}\ {\isacharcolon}{\kern0pt}{\isacharcolon}{\kern0pt}\ {\isasymAA}\ st{\isachardot}{\kern0pt}\isanewline}%
\SNIP{lemma:BooleanParameter-allInstances-generic-oclIsTypeOfBooleanParameter1-4}{%
\ \ \ \ \ \ \ \ \ \ \ \ {\isacharparenleft}{\kern0pt}{\isasymtau}\ {\isasymTurnstile}\ {\isacharparenleft}{\kern0pt}{\isacharparenleft}{\kern0pt}OclAllInstances{\isacharunderscore}{\kern0pt}generic\ pre{\isacharunderscore}{\kern0pt}post\ BooleanParameter{\isacharparenright}{\kern0pt}\isanewline}%
\SNIP{lemma:BooleanParameter-allInstances-generic-oclIsTypeOfBooleanParameter1-5}{%
\ \ \ \ \ \ \ \ \ \ \ \ \ \ \ \ \ \ \ \ \ \ {\isacharminus}{\kern0pt}{\isachargreater}{\kern0pt}forAll\isactrlsub S\isactrlsub e\isactrlsub t{\isacharparenleft}{\kern0pt}X\ {\isacharbar}{\kern0pt}\ X\ {\isachardot}{\kern0pt}oclIsTypeOf{\isacharparenleft}{\kern0pt}BooleanParameter{\isacharparenright}{\kern0pt}{\isacharparenright}{\kern0pt}{\isacharparenright}{\kern0pt}{\isacharparenright}{\kern0pt}{\isachardoublequoteclose}\isadelimproof
\endisadelimproof
\isanewline}%
\SNIP{lemma:BooleanParameter-allInstances-generic-oclIsTypeOfBooleanParameter1-6}{%
\isadelimproof
\ \ \endisadelimproof
\isatagproof
\isakeywordONE{unfolding}\isamarkupfalse%
\ OclAllInstances{\isacharunderscore}{\kern0pt}generic{\isacharunderscore}{\kern0pt}defined{\isacharbrackleft}{\kern0pt}simplified\ OclValid{\isacharunderscore}{\kern0pt}def{\isacharbrackright}{\kern0pt}\ UML{\isacharunderscore}{\kern0pt}Set{\isachardot}{\kern0pt}OclForall{\isacharunderscore}{\kern0pt}def%
\endisatagproof
\isanewline}%
\SNIP{lemma:BooleanParameter-allInstances-generic-oclIsTypeOfBooleanParameter1-7}{%
\isatagproof
\ \ \isakeywordONE{unfolding}\isamarkupfalse%
\ OclAllInstances{\isacharunderscore}{\kern0pt}generic{\isacharunderscore}{\kern0pt}def%
\endisatagproof
\isanewline}%
\SNIP{lemma:BooleanParameter-allInstances-generic-oclIsTypeOfBooleanParameter1-8}{%
\isatagproof
\ \ \isakeywordONE{apply}\isamarkupfalse%
{\isacharparenleft}{\kern0pt}rule{\isacharunderscore}{\kern0pt}tac\ x\ {\isacharequal}{\kern0pt}\ {\isasymtau}\isactrlsub {\isadigit{0}}\ \isakeywordTWO{in}\ exI{\isacharparenright}{\kern0pt}%
\endisatagproof
\isanewline}%
\SNIP{lemma:BooleanParameter-allInstances-generic-oclIsTypeOfBooleanParameter1-9}{%
\isatagproof
\ \ \isakeywordONE{unfolding}\isamarkupfalse%
\ {\isasymtau}\isactrlsub {\isadigit{0}}{\isacharunderscore}{\kern0pt}def\ OclValid{\isacharunderscore}{\kern0pt}def%
\endisatagproof
\isanewline}%
\SNIP{lemma:BooleanParameter-allInstances-generic-oclIsTypeOfBooleanParameter1-10}{%
\isatagproof
\ \ \isakeywordONE{apply}\isamarkupfalse%
{\isacharparenleft}{\kern0pt}subst\ {\isacharparenleft}{\kern0pt}{\isadigit{1}}\ {\isadigit{2}}\ {\isadigit{3}}{\isacharparenright}{\kern0pt}\ Abs{\isacharunderscore}{\kern0pt}Set\isactrlsub b\isactrlsub a\isactrlsub s\isactrlsub e{\isacharunderscore}{\kern0pt}inverse{\isacharparenright}{\kern0pt}%
\endisatagproof
\isanewline}%
\SNIP{lemma:BooleanParameter-allInstances-generic-oclIsTypeOfBooleanParameter1-11}{%
\isatagproof
\ \ \isakeywordONE{by}\isamarkupfalse%
\ simp{\isacharunderscore}{\kern0pt}all\endisatagproof
\isadelimproof
\endisadelimproof
}%
\SNIP{lemma:BrakeSystem-allInstances-at-post-oclIsTypeOfBrakeSystem1-0}{%
\setisabellecontext{Brake{\isacharunderscore}{\kern0pt}System}%
\isakeywordONE{lemma}\isamarkupfalse%
\ BrakeSystem{\isacharunderscore}{\kern0pt}allInstances{\isacharunderscore}{\kern0pt}at{\isacharunderscore}{\kern0pt}post{\isacharunderscore}{\kern0pt}oclIsTypeOf\isactrlsub B\isactrlsub r\isactrlsub a\isactrlsub k\isactrlsub e\isactrlsub S\isactrlsub y\isactrlsub s\isactrlsub t\isactrlsub e\isactrlsub m{\isadigit{1}}{\isacharcolon}{\kern0pt}\isanewline}%
\SNIP{lemma:BrakeSystem-allInstances-at-post-oclIsTypeOfBrakeSystem1-1}{%
\ \ {\isachardoublequoteopen}{\isasymexists}\ {\isasymtau}\ {\isacharcolon}{\kern0pt}{\isacharcolon}{\kern0pt}\ {\isasymAA}\ st{\isachardot}{\kern0pt}\ {\isacharparenleft}{\kern0pt}{\isasymtau}\ {\isasymTurnstile}\ {\isacharparenleft}{\kern0pt}BrakeSystem\ {\isachardot}{\kern0pt}allInstances{\isacharparenleft}{\kern0pt}{\isacharparenright}{\kern0pt}{\isacharminus}{\kern0pt}{\isachargreater}{\kern0pt}forAll\isactrlsub S\isactrlsub e\isactrlsub t{\isacharparenleft}{\kern0pt}X\ {\isacharbar}{\kern0pt}\ X\ {\isachardot}{\kern0pt}oclIsTypeOf{\isacharparenleft}{\kern0pt}BrakeSystem{\isacharparenright}{\kern0pt}{\isacharparenright}{\kern0pt}{\isacharparenright}{\kern0pt}{\isacharparenright}{\kern0pt}{\isachardoublequoteclose}\isadelimproof
\endisadelimproof
\isanewline}%
\SNIP{lemma:BrakeSystem-allInstances-at-post-oclIsTypeOfBrakeSystem1-2}{%
\isadelimproof
\ \ \endisadelimproof
\isatagproof
\isakeywordONE{unfolding}\isamarkupfalse%
\ OclAllInstances{\isacharunderscore}{\kern0pt}at{\isacharunderscore}{\kern0pt}post{\isacharunderscore}{\kern0pt}def%
\endisatagproof
\isanewline}%
\SNIP{lemma:BrakeSystem-allInstances-at-post-oclIsTypeOfBrakeSystem1-3}{%
\isatagproof
\ \ \isakeywordONE{by}\isamarkupfalse%
{\isacharparenleft}{\kern0pt}rule\ BrakeSystem{\isacharunderscore}{\kern0pt}allInstances{\isacharunderscore}{\kern0pt}generic{\isacharunderscore}{\kern0pt}oclIsTypeOf\isactrlsub B\isactrlsub r\isactrlsub a\isactrlsub k\isactrlsub e\isactrlsub S\isactrlsub y\isactrlsub s\isactrlsub t\isactrlsub e\isactrlsub m{\isadigit{1}}{\isacharcomma}{\kern0pt}\ simp{\isacharparenright}{\kern0pt}\endisatagproof
\isadelimproof
\endisadelimproof
}%
\SNIP{lemma:BrakeComponent-allInstances-at-post-oclIsTypeOfBrakeComponent1-0}{%
\setisabellecontext{Brake{\isacharunderscore}{\kern0pt}System}%
\isakeywordONE{lemma}\isamarkupfalse%
\ BrakeComponent{\isacharunderscore}{\kern0pt}allInstances{\isacharunderscore}{\kern0pt}at{\isacharunderscore}{\kern0pt}post{\isacharunderscore}{\kern0pt}oclIsTypeOf\isactrlsub B\isactrlsub r\isactrlsub a\isactrlsub k\isactrlsub e\isactrlsub C\isactrlsub o\isactrlsub m\isactrlsub p\isactrlsub o\isactrlsub n\isactrlsub e\isactrlsub n\isactrlsub t{\isadigit{1}}{\isacharcolon}{\kern0pt}\isanewline}%
\SNIP{lemma:BrakeComponent-allInstances-at-post-oclIsTypeOfBrakeComponent1-1}{%
\ \ {\isachardoublequoteopen}{\isasymexists}\ {\isasymtau}\ {\isacharcolon}{\kern0pt}{\isacharcolon}{\kern0pt}\ {\isasymAA}\ st{\isachardot}{\kern0pt}\isanewline}%
\SNIP{lemma:BrakeComponent-allInstances-at-post-oclIsTypeOfBrakeComponent1-2}{%
\ \ \ \ {\isacharparenleft}{\kern0pt}{\isasymtau}\ {\isasymTurnstile}\ {\isacharparenleft}{\kern0pt}BrakeComponent\ {\isachardot}{\kern0pt}allInstances{\isacharparenleft}{\kern0pt}{\isacharparenright}{\kern0pt}{\isacharminus}{\kern0pt}{\isachargreater}{\kern0pt}forAll\isactrlsub S\isactrlsub e\isactrlsub t{\isacharparenleft}{\kern0pt}X\ {\isacharbar}{\kern0pt}\ X\ {\isachardot}{\kern0pt}oclIsTypeOf{\isacharparenleft}{\kern0pt}BrakeComponent{\isacharparenright}{\kern0pt}{\isacharparenright}{\kern0pt}{\isacharparenright}{\kern0pt}{\isacharparenright}{\kern0pt}{\isachardoublequoteclose}\isadelimproof
\endisadelimproof
\isanewline}%
\SNIP{lemma:BrakeComponent-allInstances-at-post-oclIsTypeOfBrakeComponent1-3}{%
\isadelimproof
\ \ \endisadelimproof
\isatagproof
\isakeywordONE{unfolding}\isamarkupfalse%
\ OclAllInstances{\isacharunderscore}{\kern0pt}at{\isacharunderscore}{\kern0pt}post{\isacharunderscore}{\kern0pt}def%
\endisatagproof
\isanewline}%
\SNIP{lemma:BrakeComponent-allInstances-at-post-oclIsTypeOfBrakeComponent1-4}{%
\isatagproof
\ \ \isakeywordONE{by}\isamarkupfalse%
{\isacharparenleft}{\kern0pt}rule\ BrakeComponent{\isacharunderscore}{\kern0pt}allInstances{\isacharunderscore}{\kern0pt}generic{\isacharunderscore}{\kern0pt}oclIsTypeOf\isactrlsub B\isactrlsub r\isactrlsub a\isactrlsub k\isactrlsub e\isactrlsub C\isactrlsub o\isactrlsub m\isactrlsub p\isactrlsub o\isactrlsub n\isactrlsub e\isactrlsub n\isactrlsub t{\isadigit{1}}{\isacharcomma}{\kern0pt}\ simp{\isacharparenright}{\kern0pt}\endisatagproof
\isadelimproof
\endisadelimproof
}%
\SNIP{lemma:ABSSensor-allInstances-at-post-oclIsTypeOfABSSensor1-0}{%
\setisabellecontext{Brake{\isacharunderscore}{\kern0pt}System}%
\isakeywordONE{lemma}\isamarkupfalse%
\ ABSSensor{\isacharunderscore}{\kern0pt}allInstances{\isacharunderscore}{\kern0pt}at{\isacharunderscore}{\kern0pt}post{\isacharunderscore}{\kern0pt}oclIsTypeOf\isactrlsub A\isactrlsub B\isactrlsub S\isactrlsub S\isactrlsub e\isactrlsub n\isactrlsub s\isactrlsub o\isactrlsub r{\isadigit{1}}{\isacharcolon}{\kern0pt}\isanewline}%
\SNIP{lemma:ABSSensor-allInstances-at-post-oclIsTypeOfABSSensor1-1}{%
\ \ {\isachardoublequoteopen}{\isasymexists}\ {\isasymtau}\ {\isacharcolon}{\kern0pt}{\isacharcolon}{\kern0pt}\ {\isasymAA}\ st{\isachardot}{\kern0pt}\ {\isacharparenleft}{\kern0pt}{\isasymtau}\ {\isasymTurnstile}\ {\isacharparenleft}{\kern0pt}ABSSensor\ {\isachardot}{\kern0pt}allInstances{\isacharparenleft}{\kern0pt}{\isacharparenright}{\kern0pt}{\isacharminus}{\kern0pt}{\isachargreater}{\kern0pt}forAll\isactrlsub S\isactrlsub e\isactrlsub t{\isacharparenleft}{\kern0pt}X\ {\isacharbar}{\kern0pt}\ X\ {\isachardot}{\kern0pt}oclIsTypeOf{\isacharparenleft}{\kern0pt}ABSSensor{\isacharparenright}{\kern0pt}{\isacharparenright}{\kern0pt}{\isacharparenright}{\kern0pt}{\isacharparenright}{\kern0pt}{\isachardoublequoteclose}\isadelimproof
\endisadelimproof
\isanewline}%
\SNIP{lemma:ABSSensor-allInstances-at-post-oclIsTypeOfABSSensor1-2}{%
\isadelimproof
\ \ \endisadelimproof
\isatagproof
\isakeywordONE{unfolding}\isamarkupfalse%
\ OclAllInstances{\isacharunderscore}{\kern0pt}at{\isacharunderscore}{\kern0pt}post{\isacharunderscore}{\kern0pt}def%
\endisatagproof
\isanewline}%
\SNIP{lemma:ABSSensor-allInstances-at-post-oclIsTypeOfABSSensor1-3}{%
\isatagproof
\ \ \isakeywordONE{by}\isamarkupfalse%
{\isacharparenleft}{\kern0pt}rule\ ABSSensor{\isacharunderscore}{\kern0pt}allInstances{\isacharunderscore}{\kern0pt}generic{\isacharunderscore}{\kern0pt}oclIsTypeOf\isactrlsub A\isactrlsub B\isactrlsub S\isactrlsub S\isactrlsub e\isactrlsub n\isactrlsub s\isactrlsub o\isactrlsub r{\isadigit{1}}{\isacharcomma}{\kern0pt}\ simp{\isacharparenright}{\kern0pt}\endisatagproof
\isadelimproof
\endisadelimproof
}%
\SNIP{lemma:BrakeCaliper-allInstances-at-post-oclIsTypeOfBrakeCaliper1-0}{%
\setisabellecontext{Brake{\isacharunderscore}{\kern0pt}System}%
\isakeywordONE{lemma}\isamarkupfalse%
\ BrakeCaliper{\isacharunderscore}{\kern0pt}allInstances{\isacharunderscore}{\kern0pt}at{\isacharunderscore}{\kern0pt}post{\isacharunderscore}{\kern0pt}oclIsTypeOf\isactrlsub B\isactrlsub r\isactrlsub a\isactrlsub k\isactrlsub e\isactrlsub C\isactrlsub a\isactrlsub l\isactrlsub i\isactrlsub p\isactrlsub e\isactrlsub r{\isadigit{1}}{\isacharcolon}{\kern0pt}\isanewline}%
\SNIP{lemma:BrakeCaliper-allInstances-at-post-oclIsTypeOfBrakeCaliper1-1}{%
\ \ {\isachardoublequoteopen}{\isasymexists}\ {\isasymtau}\ {\isacharcolon}{\kern0pt}{\isacharcolon}{\kern0pt}\ {\isasymAA}\ st{\isachardot}{\kern0pt}\ {\isacharparenleft}{\kern0pt}{\isasymtau}\ {\isasymTurnstile}\ {\isacharparenleft}{\kern0pt}BrakeCaliper\ {\isachardot}{\kern0pt}allInstances{\isacharparenleft}{\kern0pt}{\isacharparenright}{\kern0pt}{\isacharminus}{\kern0pt}{\isachargreater}{\kern0pt}forAll\isactrlsub S\isactrlsub e\isactrlsub t{\isacharparenleft}{\kern0pt}X\ {\isacharbar}{\kern0pt}\ X\ {\isachardot}{\kern0pt}oclIsTypeOf{\isacharparenleft}{\kern0pt}BrakeCaliper{\isacharparenright}{\kern0pt}{\isacharparenright}{\kern0pt}{\isacharparenright}{\kern0pt}{\isacharparenright}{\kern0pt}{\isachardoublequoteclose}\isadelimproof
\endisadelimproof
\isanewline}%
\SNIP{lemma:BrakeCaliper-allInstances-at-post-oclIsTypeOfBrakeCaliper1-2}{%
\isadelimproof
\ \ \endisadelimproof
\isatagproof
\isakeywordONE{unfolding}\isamarkupfalse%
\ OclAllInstances{\isacharunderscore}{\kern0pt}at{\isacharunderscore}{\kern0pt}post{\isacharunderscore}{\kern0pt}def%
\endisatagproof
\isanewline}%
\SNIP{lemma:BrakeCaliper-allInstances-at-post-oclIsTypeOfBrakeCaliper1-3}{%
\isatagproof
\ \ \isakeywordONE{by}\isamarkupfalse%
{\isacharparenleft}{\kern0pt}rule\ BrakeCaliper{\isacharunderscore}{\kern0pt}allInstances{\isacharunderscore}{\kern0pt}generic{\isacharunderscore}{\kern0pt}oclIsTypeOf\isactrlsub B\isactrlsub r\isactrlsub a\isactrlsub k\isactrlsub e\isactrlsub C\isactrlsub a\isactrlsub l\isactrlsub i\isactrlsub p\isactrlsub e\isactrlsub r{\isadigit{1}}{\isacharcomma}{\kern0pt}\ simp{\isacharparenright}{\kern0pt}\endisatagproof
\isadelimproof
\endisadelimproof
}%
\SNIP{lemma:BrakeHose-allInstances-at-post-oclIsTypeOfBrakeHose1-0}{%
\setisabellecontext{Brake{\isacharunderscore}{\kern0pt}System}%
\isakeywordONE{lemma}\isamarkupfalse%
\ BrakeHose{\isacharunderscore}{\kern0pt}allInstances{\isacharunderscore}{\kern0pt}at{\isacharunderscore}{\kern0pt}post{\isacharunderscore}{\kern0pt}oclIsTypeOf\isactrlsub B\isactrlsub r\isactrlsub a\isactrlsub k\isactrlsub e\isactrlsub H\isactrlsub o\isactrlsub s\isactrlsub e{\isadigit{1}}{\isacharcolon}{\kern0pt}\isanewline}%
\SNIP{lemma:BrakeHose-allInstances-at-post-oclIsTypeOfBrakeHose1-1}{%
\ \ {\isachardoublequoteopen}{\isasymexists}\ {\isasymtau}\ {\isacharcolon}{\kern0pt}{\isacharcolon}{\kern0pt}\ {\isasymAA}\ st{\isachardot}{\kern0pt}\ {\isacharparenleft}{\kern0pt}{\isasymtau}\ {\isasymTurnstile}\ {\isacharparenleft}{\kern0pt}BrakeHose\ {\isachardot}{\kern0pt}allInstances{\isacharparenleft}{\kern0pt}{\isacharparenright}{\kern0pt}{\isacharminus}{\kern0pt}{\isachargreater}{\kern0pt}forAll\isactrlsub S\isactrlsub e\isactrlsub t{\isacharparenleft}{\kern0pt}X\ {\isacharbar}{\kern0pt}\ X\ {\isachardot}{\kern0pt}oclIsTypeOf{\isacharparenleft}{\kern0pt}BrakeHose{\isacharparenright}{\kern0pt}{\isacharparenright}{\kern0pt}{\isacharparenright}{\kern0pt}{\isacharparenright}{\kern0pt}{\isachardoublequoteclose}\isadelimproof
\endisadelimproof
\isanewline}%
\SNIP{lemma:BrakeHose-allInstances-at-post-oclIsTypeOfBrakeHose1-2}{%
\isadelimproof
\ \ \endisadelimproof
\isatagproof
\isakeywordONE{unfolding}\isamarkupfalse%
\ OclAllInstances{\isacharunderscore}{\kern0pt}at{\isacharunderscore}{\kern0pt}post{\isacharunderscore}{\kern0pt}def%
\endisatagproof
\isanewline}%
\SNIP{lemma:BrakeHose-allInstances-at-post-oclIsTypeOfBrakeHose1-3}{%
\isatagproof
\ \ \isakeywordONE{by}\isamarkupfalse%
{\isacharparenleft}{\kern0pt}rule\ BrakeHose{\isacharunderscore}{\kern0pt}allInstances{\isacharunderscore}{\kern0pt}generic{\isacharunderscore}{\kern0pt}oclIsTypeOf\isactrlsub B\isactrlsub r\isactrlsub a\isactrlsub k\isactrlsub e\isactrlsub H\isactrlsub o\isactrlsub s\isactrlsub e{\isadigit{1}}{\isacharcomma}{\kern0pt}\ simp{\isacharparenright}{\kern0pt}\endisatagproof
\isadelimproof
\endisadelimproof
}%
\SNIP{lemma:BrakeDisk-allInstances-at-post-oclIsTypeOfBrakeDisk1-0}{%
\setisabellecontext{Brake{\isacharunderscore}{\kern0pt}System}%
\isakeywordONE{lemma}\isamarkupfalse%
\ BrakeDisk{\isacharunderscore}{\kern0pt}allInstances{\isacharunderscore}{\kern0pt}at{\isacharunderscore}{\kern0pt}post{\isacharunderscore}{\kern0pt}oclIsTypeOf\isactrlsub B\isactrlsub r\isactrlsub a\isactrlsub k\isactrlsub e\isactrlsub D\isactrlsub i\isactrlsub s\isactrlsub k{\isadigit{1}}{\isacharcolon}{\kern0pt}\isanewline}%
\SNIP{lemma:BrakeDisk-allInstances-at-post-oclIsTypeOfBrakeDisk1-1}{%
\ \ {\isachardoublequoteopen}{\isasymexists}\ {\isasymtau}\ {\isacharcolon}{\kern0pt}{\isacharcolon}{\kern0pt}\ {\isasymAA}\ st{\isachardot}{\kern0pt}\ {\isacharparenleft}{\kern0pt}{\isasymtau}\ {\isasymTurnstile}\ {\isacharparenleft}{\kern0pt}BrakeDisk\ {\isachardot}{\kern0pt}allInstances{\isacharparenleft}{\kern0pt}{\isacharparenright}{\kern0pt}{\isacharminus}{\kern0pt}{\isachargreater}{\kern0pt}forAll\isactrlsub S\isactrlsub e\isactrlsub t{\isacharparenleft}{\kern0pt}X\ {\isacharbar}{\kern0pt}\ X\ {\isachardot}{\kern0pt}oclIsTypeOf{\isacharparenleft}{\kern0pt}BrakeDisk{\isacharparenright}{\kern0pt}{\isacharparenright}{\kern0pt}{\isacharparenright}{\kern0pt}{\isacharparenright}{\kern0pt}{\isachardoublequoteclose}\isadelimproof
\endisadelimproof
\isanewline}%
\SNIP{lemma:BrakeDisk-allInstances-at-post-oclIsTypeOfBrakeDisk1-2}{%
\isadelimproof
\ \ \endisadelimproof
\isatagproof
\isakeywordONE{unfolding}\isamarkupfalse%
\ OclAllInstances{\isacharunderscore}{\kern0pt}at{\isacharunderscore}{\kern0pt}post{\isacharunderscore}{\kern0pt}def%
\endisatagproof
\isanewline}%
\SNIP{lemma:BrakeDisk-allInstances-at-post-oclIsTypeOfBrakeDisk1-3}{%
\isatagproof
\ \ \isakeywordONE{by}\isamarkupfalse%
{\isacharparenleft}{\kern0pt}rule\ BrakeDisk{\isacharunderscore}{\kern0pt}allInstances{\isacharunderscore}{\kern0pt}generic{\isacharunderscore}{\kern0pt}oclIsTypeOf\isactrlsub B\isactrlsub r\isactrlsub a\isactrlsub k\isactrlsub e\isactrlsub D\isactrlsub i\isactrlsub s\isactrlsub k{\isadigit{1}}{\isacharcomma}{\kern0pt}\ simp{\isacharparenright}{\kern0pt}\endisatagproof
\isadelimproof
\endisadelimproof
}%
\SNIP{lemma:BrakePad-allInstances-at-post-oclIsTypeOfBrakePad1-0}{%
\setisabellecontext{Brake{\isacharunderscore}{\kern0pt}System}%
\isakeywordONE{lemma}\isamarkupfalse%
\ BrakePad{\isacharunderscore}{\kern0pt}allInstances{\isacharunderscore}{\kern0pt}at{\isacharunderscore}{\kern0pt}post{\isacharunderscore}{\kern0pt}oclIsTypeOf\isactrlsub B\isactrlsub r\isactrlsub a\isactrlsub k\isactrlsub e\isactrlsub P\isactrlsub a\isactrlsub d{\isadigit{1}}{\isacharcolon}{\kern0pt}\isanewline}%
\SNIP{lemma:BrakePad-allInstances-at-post-oclIsTypeOfBrakePad1-1}{%
\ \ {\isachardoublequoteopen}{\isasymexists}\ {\isasymtau}\ {\isacharcolon}{\kern0pt}{\isacharcolon}{\kern0pt}\ {\isasymAA}\ st{\isachardot}{\kern0pt}\ {\isacharparenleft}{\kern0pt}{\isasymtau}\ {\isasymTurnstile}\ {\isacharparenleft}{\kern0pt}BrakePad\ {\isachardot}{\kern0pt}allInstances{\isacharparenleft}{\kern0pt}{\isacharparenright}{\kern0pt}{\isacharminus}{\kern0pt}{\isachargreater}{\kern0pt}forAll\isactrlsub S\isactrlsub e\isactrlsub t{\isacharparenleft}{\kern0pt}X\ {\isacharbar}{\kern0pt}\ X\ {\isachardot}{\kern0pt}oclIsTypeOf{\isacharparenleft}{\kern0pt}BrakePad{\isacharparenright}{\kern0pt}{\isacharparenright}{\kern0pt}{\isacharparenright}{\kern0pt}{\isacharparenright}{\kern0pt}{\isachardoublequoteclose}\isadelimproof
\endisadelimproof
\isanewline}%
\SNIP{lemma:BrakePad-allInstances-at-post-oclIsTypeOfBrakePad1-2}{%
\isadelimproof
\ \ \endisadelimproof
\isatagproof
\isakeywordONE{unfolding}\isamarkupfalse%
\ OclAllInstances{\isacharunderscore}{\kern0pt}at{\isacharunderscore}{\kern0pt}post{\isacharunderscore}{\kern0pt}def%
\endisatagproof
\isanewline}%
\SNIP{lemma:BrakePad-allInstances-at-post-oclIsTypeOfBrakePad1-3}{%
\isatagproof
\ \ \isakeywordONE{by}\isamarkupfalse%
{\isacharparenleft}{\kern0pt}rule\ BrakePad{\isacharunderscore}{\kern0pt}allInstances{\isacharunderscore}{\kern0pt}generic{\isacharunderscore}{\kern0pt}oclIsTypeOf\isactrlsub B\isactrlsub r\isactrlsub a\isactrlsub k\isactrlsub e\isactrlsub P\isactrlsub a\isactrlsub d{\isadigit{1}}{\isacharcomma}{\kern0pt}\ simp{\isacharparenright}{\kern0pt}\endisatagproof
\isadelimproof
\endisadelimproof
}%
\SNIP{lemma:CAD-Model-allInstances-at-post-oclIsTypeOfCAD-Model1-0}{%
\setisabellecontext{Brake{\isacharunderscore}{\kern0pt}System}%
\isakeywordONE{lemma}\isamarkupfalse%
\ CAD{\isacharunderscore}{\kern0pt}Model{\isacharunderscore}{\kern0pt}allInstances{\isacharunderscore}{\kern0pt}at{\isacharunderscore}{\kern0pt}post{\isacharunderscore}{\kern0pt}oclIsTypeOf\isactrlsub C\isactrlsub A\isactrlsub D\isactrlsub {\isacharunderscore}{\kern0pt}\isactrlsub M\isactrlsub o\isactrlsub d\isactrlsub e\isactrlsub l{\isadigit{1}}{\isacharcolon}{\kern0pt}\isanewline}%
\SNIP{lemma:CAD-Model-allInstances-at-post-oclIsTypeOfCAD-Model1-1}{%
\ \ {\isachardoublequoteopen}{\isasymexists}\ {\isasymtau}\ {\isacharcolon}{\kern0pt}{\isacharcolon}{\kern0pt}\ {\isasymAA}\ st{\isachardot}{\kern0pt}\ {\isacharparenleft}{\kern0pt}{\isasymtau}\ {\isasymTurnstile}\ {\isacharparenleft}{\kern0pt}CAD{\isacharunderscore}{\kern0pt}Model\ {\isachardot}{\kern0pt}allInstances{\isacharparenleft}{\kern0pt}{\isacharparenright}{\kern0pt}{\isacharminus}{\kern0pt}{\isachargreater}{\kern0pt}forAll\isactrlsub S\isactrlsub e\isactrlsub t{\isacharparenleft}{\kern0pt}X\ {\isacharbar}{\kern0pt}\ X\ {\isachardot}{\kern0pt}oclIsTypeOf{\isacharparenleft}{\kern0pt}CAD{\isacharunderscore}{\kern0pt}Model{\isacharparenright}{\kern0pt}{\isacharparenright}{\kern0pt}{\isacharparenright}{\kern0pt}{\isacharparenright}{\kern0pt}{\isachardoublequoteclose}\isadelimproof
\endisadelimproof
\isanewline}%
\SNIP{lemma:CAD-Model-allInstances-at-post-oclIsTypeOfCAD-Model1-2}{%
\isadelimproof
\ \ \endisadelimproof
\isatagproof
\isakeywordONE{unfolding}\isamarkupfalse%
\ OclAllInstances{\isacharunderscore}{\kern0pt}at{\isacharunderscore}{\kern0pt}post{\isacharunderscore}{\kern0pt}def%
\endisatagproof
\isanewline}%
\SNIP{lemma:CAD-Model-allInstances-at-post-oclIsTypeOfCAD-Model1-3}{%
\isatagproof
\ \ \isakeywordONE{by}\isamarkupfalse%
{\isacharparenleft}{\kern0pt}rule\ CAD{\isacharunderscore}{\kern0pt}Model{\isacharunderscore}{\kern0pt}allInstances{\isacharunderscore}{\kern0pt}generic{\isacharunderscore}{\kern0pt}oclIsTypeOf\isactrlsub C\isactrlsub A\isactrlsub D\isactrlsub {\isacharunderscore}{\kern0pt}\isactrlsub M\isactrlsub o\isactrlsub d\isactrlsub e\isactrlsub l{\isadigit{1}}{\isacharcomma}{\kern0pt}\ simp{\isacharparenright}{\kern0pt}\endisatagproof
\isadelimproof
\endisadelimproof
}%
\SNIP{lemma:Namespace-allInstances-at-post-oclIsTypeOfNamespace1-0}{%
\setisabellecontext{Brake{\isacharunderscore}{\kern0pt}System}%
\isakeywordONE{lemma}\isamarkupfalse%
\ Namespace{\isacharunderscore}{\kern0pt}allInstances{\isacharunderscore}{\kern0pt}at{\isacharunderscore}{\kern0pt}post{\isacharunderscore}{\kern0pt}oclIsTypeOf\isactrlsub N\isactrlsub a\isactrlsub m\isactrlsub e\isactrlsub s\isactrlsub p\isactrlsub a\isactrlsub c\isactrlsub e{\isadigit{1}}{\isacharcolon}{\kern0pt}\isanewline}%
\SNIP{lemma:Namespace-allInstances-at-post-oclIsTypeOfNamespace1-1}{%
\ \ {\isachardoublequoteopen}{\isasymexists}\ {\isasymtau}\ {\isacharcolon}{\kern0pt}{\isacharcolon}{\kern0pt}\ {\isasymAA}\ st{\isachardot}{\kern0pt}\ {\isacharparenleft}{\kern0pt}{\isasymtau}\ {\isasymTurnstile}\ {\isacharparenleft}{\kern0pt}Namespace\ {\isachardot}{\kern0pt}allInstances{\isacharparenleft}{\kern0pt}{\isacharparenright}{\kern0pt}{\isacharminus}{\kern0pt}{\isachargreater}{\kern0pt}forAll\isactrlsub S\isactrlsub e\isactrlsub t{\isacharparenleft}{\kern0pt}X\ {\isacharbar}{\kern0pt}\ X\ {\isachardot}{\kern0pt}oclIsTypeOf{\isacharparenleft}{\kern0pt}Namespace{\isacharparenright}{\kern0pt}{\isacharparenright}{\kern0pt}{\isacharparenright}{\kern0pt}{\isacharparenright}{\kern0pt}{\isachardoublequoteclose}\isadelimproof
\endisadelimproof
\isanewline}%
\SNIP{lemma:Namespace-allInstances-at-post-oclIsTypeOfNamespace1-2}{%
\isadelimproof
\ \ \endisadelimproof
\isatagproof
\isakeywordONE{unfolding}\isamarkupfalse%
\ OclAllInstances{\isacharunderscore}{\kern0pt}at{\isacharunderscore}{\kern0pt}post{\isacharunderscore}{\kern0pt}def%
\endisatagproof
\isanewline}%
\SNIP{lemma:Namespace-allInstances-at-post-oclIsTypeOfNamespace1-3}{%
\isatagproof
\ \ \isakeywordONE{by}\isamarkupfalse%
{\isacharparenleft}{\kern0pt}rule\ Namespace{\isacharunderscore}{\kern0pt}allInstances{\isacharunderscore}{\kern0pt}generic{\isacharunderscore}{\kern0pt}oclIsTypeOf\isactrlsub N\isactrlsub a\isactrlsub m\isactrlsub e\isactrlsub s\isactrlsub p\isactrlsub a\isactrlsub c\isactrlsub e{\isadigit{1}}{\isacharcomma}{\kern0pt}\ simp{\isacharparenright}{\kern0pt}\endisatagproof
\isadelimproof
\endisadelimproof
}%
\SNIP{lemma:Parameter-allInstances-at-post-oclIsTypeOfParameter1-0}{%
\setisabellecontext{Brake{\isacharunderscore}{\kern0pt}System}%
\isakeywordONE{lemma}\isamarkupfalse%
\ Parameter{\isacharunderscore}{\kern0pt}allInstances{\isacharunderscore}{\kern0pt}at{\isacharunderscore}{\kern0pt}post{\isacharunderscore}{\kern0pt}oclIsTypeOf\isactrlsub P\isactrlsub a\isactrlsub r\isactrlsub a\isactrlsub m\isactrlsub e\isactrlsub t\isactrlsub e\isactrlsub r{\isadigit{1}}{\isacharcolon}{\kern0pt}\isanewline}%
\SNIP{lemma:Parameter-allInstances-at-post-oclIsTypeOfParameter1-1}{%
\ \ {\isachardoublequoteopen}{\isasymexists}\ {\isasymtau}\ {\isacharcolon}{\kern0pt}{\isacharcolon}{\kern0pt}\ {\isasymAA}\ st{\isachardot}{\kern0pt}\ {\isacharparenleft}{\kern0pt}{\isasymtau}\ {\isasymTurnstile}\ {\isacharparenleft}{\kern0pt}Parameter\ {\isachardot}{\kern0pt}allInstances{\isacharparenleft}{\kern0pt}{\isacharparenright}{\kern0pt}{\isacharminus}{\kern0pt}{\isachargreater}{\kern0pt}forAll\isactrlsub S\isactrlsub e\isactrlsub t{\isacharparenleft}{\kern0pt}X\ {\isacharbar}{\kern0pt}\ X\ {\isachardot}{\kern0pt}oclIsTypeOf{\isacharparenleft}{\kern0pt}Parameter{\isacharparenright}{\kern0pt}{\isacharparenright}{\kern0pt}{\isacharparenright}{\kern0pt}{\isacharparenright}{\kern0pt}{\isachardoublequoteclose}\isadelimproof
\endisadelimproof
\isanewline}%
\SNIP{lemma:Parameter-allInstances-at-post-oclIsTypeOfParameter1-2}{%
\isadelimproof
\ \ \endisadelimproof
\isatagproof
\isakeywordONE{unfolding}\isamarkupfalse%
\ OclAllInstances{\isacharunderscore}{\kern0pt}at{\isacharunderscore}{\kern0pt}post{\isacharunderscore}{\kern0pt}def%
\endisatagproof
\isanewline}%
\SNIP{lemma:Parameter-allInstances-at-post-oclIsTypeOfParameter1-3}{%
\isatagproof
\ \ \isakeywordONE{by}\isamarkupfalse%
{\isacharparenleft}{\kern0pt}rule\ Parameter{\isacharunderscore}{\kern0pt}allInstances{\isacharunderscore}{\kern0pt}generic{\isacharunderscore}{\kern0pt}oclIsTypeOf\isactrlsub P\isactrlsub a\isactrlsub r\isactrlsub a\isactrlsub m\isactrlsub e\isactrlsub t\isactrlsub e\isactrlsub r{\isadigit{1}}{\isacharcomma}{\kern0pt}\ simp{\isacharparenright}{\kern0pt}\endisatagproof
\isadelimproof
\endisadelimproof
}%
\SNIP{lemma:NumericParameter-allInstances-at-post-oclIsTypeOfNumericParameter1-0}{%
\setisabellecontext{Brake{\isacharunderscore}{\kern0pt}System}%
\isakeywordONE{lemma}\isamarkupfalse%
\ NumericParameter{\isacharunderscore}{\kern0pt}allInstances{\isacharunderscore}{\kern0pt}at{\isacharunderscore}{\kern0pt}post{\isacharunderscore}{\kern0pt}oclIsTypeOf\isactrlsub N\isactrlsub u\isactrlsub m\isactrlsub e\isactrlsub r\isactrlsub i\isactrlsub c\isactrlsub P\isactrlsub a\isactrlsub r\isactrlsub a\isactrlsub m\isactrlsub e\isactrlsub t\isactrlsub e\isactrlsub r{\isadigit{1}}{\isacharcolon}{\kern0pt}\isanewline}%
\SNIP{lemma:NumericParameter-allInstances-at-post-oclIsTypeOfNumericParameter1-1}{%
\ \ {\isachardoublequoteopen}{\isasymexists}\ {\isasymtau}\ {\isacharcolon}{\kern0pt}{\isacharcolon}{\kern0pt}\ {\isasymAA}\ st{\isachardot}{\kern0pt}\isanewline}%
\SNIP{lemma:NumericParameter-allInstances-at-post-oclIsTypeOfNumericParameter1-2}{%
\ \ \ \ {\isacharparenleft}{\kern0pt}{\isasymtau}\ {\isasymTurnstile}\ {\isacharparenleft}{\kern0pt}NumericParameter\ {\isachardot}{\kern0pt}allInstances{\isacharparenleft}{\kern0pt}{\isacharparenright}{\kern0pt}{\isacharminus}{\kern0pt}{\isachargreater}{\kern0pt}forAll\isactrlsub S\isactrlsub e\isactrlsub t{\isacharparenleft}{\kern0pt}X\ {\isacharbar}{\kern0pt}\ X\ {\isachardot}{\kern0pt}oclIsTypeOf{\isacharparenleft}{\kern0pt}NumericParameter{\isacharparenright}{\kern0pt}{\isacharparenright}{\kern0pt}{\isacharparenright}{\kern0pt}{\isacharparenright}{\kern0pt}{\isachardoublequoteclose}\isadelimproof
\endisadelimproof
\isanewline}%
\SNIP{lemma:NumericParameter-allInstances-at-post-oclIsTypeOfNumericParameter1-3}{%
\isadelimproof
\ \ \endisadelimproof
\isatagproof
\isakeywordONE{unfolding}\isamarkupfalse%
\ OclAllInstances{\isacharunderscore}{\kern0pt}at{\isacharunderscore}{\kern0pt}post{\isacharunderscore}{\kern0pt}def%
\endisatagproof
\isanewline}%
\SNIP{lemma:NumericParameter-allInstances-at-post-oclIsTypeOfNumericParameter1-4}{%
\isatagproof
\ \ \isakeywordONE{by}\isamarkupfalse%
{\isacharparenleft}{\kern0pt}rule\ NumericParameter{\isacharunderscore}{\kern0pt}allInstances{\isacharunderscore}{\kern0pt}generic{\isacharunderscore}{\kern0pt}oclIsTypeOf\isactrlsub N\isactrlsub u\isactrlsub m\isactrlsub e\isactrlsub r\isactrlsub i\isactrlsub c\isactrlsub P\isactrlsub a\isactrlsub r\isactrlsub a\isactrlsub m\isactrlsub e\isactrlsub t\isactrlsub e\isactrlsub r{\isadigit{1}}{\isacharcomma}{\kern0pt}%
\endisatagproof
\isanewline}%
\SNIP{lemma:NumericParameter-allInstances-at-post-oclIsTypeOfNumericParameter1-5}{%
\isatagproof
\ \ \ \ \ \ simp{\isacharparenright}{\kern0pt}\endisatagproof
\isadelimproof
\endisadelimproof
}%
\SNIP{lemma:StringParameter-allInstances-at-post-oclIsTypeOfStringParameter1-0}{%
\setisabellecontext{Brake{\isacharunderscore}{\kern0pt}System}%
\isakeywordONE{lemma}\isamarkupfalse%
\ StringParameter{\isacharunderscore}{\kern0pt}allInstances{\isacharunderscore}{\kern0pt}at{\isacharunderscore}{\kern0pt}post{\isacharunderscore}{\kern0pt}oclIsTypeOf\isactrlsub S\isactrlsub t\isactrlsub r\isactrlsub i\isactrlsub n\isactrlsub g\isactrlsub P\isactrlsub a\isactrlsub r\isactrlsub a\isactrlsub m\isactrlsub e\isactrlsub t\isactrlsub e\isactrlsub r{\isadigit{1}}{\isacharcolon}{\kern0pt}\isanewline}%
\SNIP{lemma:StringParameter-allInstances-at-post-oclIsTypeOfStringParameter1-1}{%
\ \ {\isachardoublequoteopen}{\isasymexists}\ {\isasymtau}\ {\isacharcolon}{\kern0pt}{\isacharcolon}{\kern0pt}\ {\isasymAA}\ st{\isachardot}{\kern0pt}\isanewline}%
\SNIP{lemma:StringParameter-allInstances-at-post-oclIsTypeOfStringParameter1-2}{%
\ \ \ \ {\isacharparenleft}{\kern0pt}{\isasymtau}\ {\isasymTurnstile}\ {\isacharparenleft}{\kern0pt}StringParameter\ {\isachardot}{\kern0pt}allInstances{\isacharparenleft}{\kern0pt}{\isacharparenright}{\kern0pt}{\isacharminus}{\kern0pt}{\isachargreater}{\kern0pt}forAll\isactrlsub S\isactrlsub e\isactrlsub t{\isacharparenleft}{\kern0pt}X\ {\isacharbar}{\kern0pt}\ X\ {\isachardot}{\kern0pt}oclIsTypeOf{\isacharparenleft}{\kern0pt}StringParameter{\isacharparenright}{\kern0pt}{\isacharparenright}{\kern0pt}{\isacharparenright}{\kern0pt}{\isacharparenright}{\kern0pt}{\isachardoublequoteclose}\isadelimproof
\endisadelimproof
\isanewline}%
\SNIP{lemma:StringParameter-allInstances-at-post-oclIsTypeOfStringParameter1-3}{%
\isadelimproof
\ \ \endisadelimproof
\isatagproof
\isakeywordONE{unfolding}\isamarkupfalse%
\ OclAllInstances{\isacharunderscore}{\kern0pt}at{\isacharunderscore}{\kern0pt}post{\isacharunderscore}{\kern0pt}def%
\endisatagproof
\isanewline}%
\SNIP{lemma:StringParameter-allInstances-at-post-oclIsTypeOfStringParameter1-4}{%
\isatagproof
\ \ \isakeywordONE{by}\isamarkupfalse%
{\isacharparenleft}{\kern0pt}rule\ StringParameter{\isacharunderscore}{\kern0pt}allInstances{\isacharunderscore}{\kern0pt}generic{\isacharunderscore}{\kern0pt}oclIsTypeOf\isactrlsub S\isactrlsub t\isactrlsub r\isactrlsub i\isactrlsub n\isactrlsub g\isactrlsub P\isactrlsub a\isactrlsub r\isactrlsub a\isactrlsub m\isactrlsub e\isactrlsub t\isactrlsub e\isactrlsub r{\isadigit{1}}{\isacharcomma}{\kern0pt}\ simp{\isacharparenright}{\kern0pt}\endisatagproof
\isadelimproof
\endisadelimproof
}%
\SNIP{lemma:BooleanParameter-allInstances-at-post-oclIsTypeOfBooleanParameter1-0}{%
\setisabellecontext{Brake{\isacharunderscore}{\kern0pt}System}%
\isakeywordONE{lemma}\isamarkupfalse%
\ BooleanParameter{\isacharunderscore}{\kern0pt}allInstances{\isacharunderscore}{\kern0pt}at{\isacharunderscore}{\kern0pt}post{\isacharunderscore}{\kern0pt}oclIsTypeOf\isactrlsub B\isactrlsub o\isactrlsub o\isactrlsub l\isactrlsub e\isactrlsub a\isactrlsub n\isactrlsub P\isactrlsub a\isactrlsub r\isactrlsub a\isactrlsub m\isactrlsub e\isactrlsub t\isactrlsub e\isactrlsub r{\isadigit{1}}{\isacharcolon}{\kern0pt}\isanewline}%
\SNIP{lemma:BooleanParameter-allInstances-at-post-oclIsTypeOfBooleanParameter1-1}{%
\ \ {\isachardoublequoteopen}{\isasymexists}\ {\isasymtau}\ {\isacharcolon}{\kern0pt}{\isacharcolon}{\kern0pt}\ {\isasymAA}\ st{\isachardot}{\kern0pt}\isanewline}%
\SNIP{lemma:BooleanParameter-allInstances-at-post-oclIsTypeOfBooleanParameter1-2}{%
\ \ \ \ {\isacharparenleft}{\kern0pt}{\isasymtau}\ {\isasymTurnstile}\ {\isacharparenleft}{\kern0pt}BooleanParameter\ {\isachardot}{\kern0pt}allInstances{\isacharparenleft}{\kern0pt}{\isacharparenright}{\kern0pt}{\isacharminus}{\kern0pt}{\isachargreater}{\kern0pt}forAll\isactrlsub S\isactrlsub e\isactrlsub t{\isacharparenleft}{\kern0pt}X\ {\isacharbar}{\kern0pt}\ X\ {\isachardot}{\kern0pt}oclIsTypeOf{\isacharparenleft}{\kern0pt}BooleanParameter{\isacharparenright}{\kern0pt}{\isacharparenright}{\kern0pt}{\isacharparenright}{\kern0pt}{\isacharparenright}{\kern0pt}{\isachardoublequoteclose}\isadelimproof
\endisadelimproof
\isanewline}%
\SNIP{lemma:BooleanParameter-allInstances-at-post-oclIsTypeOfBooleanParameter1-3}{%
\isadelimproof
\ \ \endisadelimproof
\isatagproof
\isakeywordONE{unfolding}\isamarkupfalse%
\ OclAllInstances{\isacharunderscore}{\kern0pt}at{\isacharunderscore}{\kern0pt}post{\isacharunderscore}{\kern0pt}def%
\endisatagproof
\isanewline}%
\SNIP{lemma:BooleanParameter-allInstances-at-post-oclIsTypeOfBooleanParameter1-4}{%
\isatagproof
\ \ \isakeywordONE{by}\isamarkupfalse%
{\isacharparenleft}{\kern0pt}rule\ BooleanParameter{\isacharunderscore}{\kern0pt}allInstances{\isacharunderscore}{\kern0pt}generic{\isacharunderscore}{\kern0pt}oclIsTypeOf\isactrlsub B\isactrlsub o\isactrlsub o\isactrlsub l\isactrlsub e\isactrlsub a\isactrlsub n\isactrlsub P\isactrlsub a\isactrlsub r\isactrlsub a\isactrlsub m\isactrlsub e\isactrlsub t\isactrlsub e\isactrlsub r{\isadigit{1}}{\isacharcomma}{\kern0pt}\ simp{\isacharparenright}{\kern0pt}\endisatagproof
\isadelimproof
\endisadelimproof
}%
\SNIP{lemma:BrakeSystem-allInstances-at-pre-oclIsTypeOfBrakeSystem1-0}{%
\setisabellecontext{Brake{\isacharunderscore}{\kern0pt}System}%
\isakeywordONE{lemma}\isamarkupfalse%
\ BrakeSystem{\isacharunderscore}{\kern0pt}allInstances{\isacharunderscore}{\kern0pt}at{\isacharunderscore}{\kern0pt}pre{\isacharunderscore}{\kern0pt}oclIsTypeOf\isactrlsub B\isactrlsub r\isactrlsub a\isactrlsub k\isactrlsub e\isactrlsub S\isactrlsub y\isactrlsub s\isactrlsub t\isactrlsub e\isactrlsub m{\isadigit{1}}{\isacharcolon}{\kern0pt}\isanewline}%
\SNIP{lemma:BrakeSystem-allInstances-at-pre-oclIsTypeOfBrakeSystem1-1}{%
\ \ {\isachardoublequoteopen}{\isasymexists}\ {\isasymtau}\ {\isacharcolon}{\kern0pt}{\isacharcolon}{\kern0pt}\ {\isasymAA}\ st{\isachardot}{\kern0pt}\isanewline}%
\SNIP{lemma:BrakeSystem-allInstances-at-pre-oclIsTypeOfBrakeSystem1-2}{%
\ \ \ \ {\isacharparenleft}{\kern0pt}{\isasymtau}\ {\isasymTurnstile}\ {\isacharparenleft}{\kern0pt}BrakeSystem\ {\isachardot}{\kern0pt}allInstances{\isacharat}{\kern0pt}pre{\isacharparenleft}{\kern0pt}{\isacharparenright}{\kern0pt}{\isacharminus}{\kern0pt}{\isachargreater}{\kern0pt}forAll\isactrlsub S\isactrlsub e\isactrlsub t{\isacharparenleft}{\kern0pt}X\ {\isacharbar}{\kern0pt}\ X\ {\isachardot}{\kern0pt}oclIsTypeOf{\isacharparenleft}{\kern0pt}BrakeSystem{\isacharparenright}{\kern0pt}{\isacharparenright}{\kern0pt}{\isacharparenright}{\kern0pt}{\isacharparenright}{\kern0pt}{\isachardoublequoteclose}\isadelimproof
\endisadelimproof
\isanewline}%
\SNIP{lemma:BrakeSystem-allInstances-at-pre-oclIsTypeOfBrakeSystem1-3}{%
\isadelimproof
\ \ \endisadelimproof
\isatagproof
\isakeywordONE{unfolding}\isamarkupfalse%
\ OclAllInstances{\isacharunderscore}{\kern0pt}at{\isacharunderscore}{\kern0pt}pre{\isacharunderscore}{\kern0pt}def%
\endisatagproof
\isanewline}%
\SNIP{lemma:BrakeSystem-allInstances-at-pre-oclIsTypeOfBrakeSystem1-4}{%
\isatagproof
\ \ \isakeywordONE{by}\isamarkupfalse%
{\isacharparenleft}{\kern0pt}rule\ BrakeSystem{\isacharunderscore}{\kern0pt}allInstances{\isacharunderscore}{\kern0pt}generic{\isacharunderscore}{\kern0pt}oclIsTypeOf\isactrlsub B\isactrlsub r\isactrlsub a\isactrlsub k\isactrlsub e\isactrlsub S\isactrlsub y\isactrlsub s\isactrlsub t\isactrlsub e\isactrlsub m{\isadigit{1}}{\isacharcomma}{\kern0pt}\ simp{\isacharparenright}{\kern0pt}\endisatagproof
\isadelimproof
\endisadelimproof
}%
\SNIP{lemma:BrakeComponent-allInstances-at-pre-oclIsTypeOfBrakeComponent1-0}{%
\setisabellecontext{Brake{\isacharunderscore}{\kern0pt}System}%
\isakeywordONE{lemma}\isamarkupfalse%
\ BrakeComponent{\isacharunderscore}{\kern0pt}allInstances{\isacharunderscore}{\kern0pt}at{\isacharunderscore}{\kern0pt}pre{\isacharunderscore}{\kern0pt}oclIsTypeOf\isactrlsub B\isactrlsub r\isactrlsub a\isactrlsub k\isactrlsub e\isactrlsub C\isactrlsub o\isactrlsub m\isactrlsub p\isactrlsub o\isactrlsub n\isactrlsub e\isactrlsub n\isactrlsub t{\isadigit{1}}{\isacharcolon}{\kern0pt}\isanewline}%
\SNIP{lemma:BrakeComponent-allInstances-at-pre-oclIsTypeOfBrakeComponent1-1}{%
\ \ {\isachardoublequoteopen}{\isasymexists}\ {\isasymtau}\ {\isacharcolon}{\kern0pt}{\isacharcolon}{\kern0pt}\ {\isasymAA}\ st{\isachardot}{\kern0pt}\isanewline}%
\SNIP{lemma:BrakeComponent-allInstances-at-pre-oclIsTypeOfBrakeComponent1-2}{%
\ \ \ \ {\isacharparenleft}{\kern0pt}{\isasymtau}\ {\isasymTurnstile}\ {\isacharparenleft}{\kern0pt}BrakeComponent\ {\isachardot}{\kern0pt}allInstances{\isacharat}{\kern0pt}pre{\isacharparenleft}{\kern0pt}{\isacharparenright}{\kern0pt}{\isacharminus}{\kern0pt}{\isachargreater}{\kern0pt}forAll\isactrlsub S\isactrlsub e\isactrlsub t{\isacharparenleft}{\kern0pt}X\ {\isacharbar}{\kern0pt}\ X\ {\isachardot}{\kern0pt}oclIsTypeOf{\isacharparenleft}{\kern0pt}BrakeComponent{\isacharparenright}{\kern0pt}{\isacharparenright}{\kern0pt}{\isacharparenright}{\kern0pt}{\isacharparenright}{\kern0pt}{\isachardoublequoteclose}\isadelimproof
\endisadelimproof
\isanewline}%
\SNIP{lemma:BrakeComponent-allInstances-at-pre-oclIsTypeOfBrakeComponent1-3}{%
\isadelimproof
\ \ \endisadelimproof
\isatagproof
\isakeywordONE{unfolding}\isamarkupfalse%
\ OclAllInstances{\isacharunderscore}{\kern0pt}at{\isacharunderscore}{\kern0pt}pre{\isacharunderscore}{\kern0pt}def%
\endisatagproof
\isanewline}%
\SNIP{lemma:BrakeComponent-allInstances-at-pre-oclIsTypeOfBrakeComponent1-4}{%
\isatagproof
\ \ \isakeywordONE{by}\isamarkupfalse%
{\isacharparenleft}{\kern0pt}rule\ BrakeComponent{\isacharunderscore}{\kern0pt}allInstances{\isacharunderscore}{\kern0pt}generic{\isacharunderscore}{\kern0pt}oclIsTypeOf\isactrlsub B\isactrlsub r\isactrlsub a\isactrlsub k\isactrlsub e\isactrlsub C\isactrlsub o\isactrlsub m\isactrlsub p\isactrlsub o\isactrlsub n\isactrlsub e\isactrlsub n\isactrlsub t{\isadigit{1}}{\isacharcomma}{\kern0pt}\ simp{\isacharparenright}{\kern0pt}\endisatagproof
\isadelimproof
\endisadelimproof
}%
\SNIP{lemma:ABSSensor-allInstances-at-pre-oclIsTypeOfABSSensor1-0}{%
\setisabellecontext{Brake{\isacharunderscore}{\kern0pt}System}%
\isakeywordONE{lemma}\isamarkupfalse%
\ ABSSensor{\isacharunderscore}{\kern0pt}allInstances{\isacharunderscore}{\kern0pt}at{\isacharunderscore}{\kern0pt}pre{\isacharunderscore}{\kern0pt}oclIsTypeOf\isactrlsub A\isactrlsub B\isactrlsub S\isactrlsub S\isactrlsub e\isactrlsub n\isactrlsub s\isactrlsub o\isactrlsub r{\isadigit{1}}{\isacharcolon}{\kern0pt}\isanewline}%
\SNIP{lemma:ABSSensor-allInstances-at-pre-oclIsTypeOfABSSensor1-1}{%
\ \ {\isachardoublequoteopen}{\isasymexists}\ {\isasymtau}\ {\isacharcolon}{\kern0pt}{\isacharcolon}{\kern0pt}\ {\isasymAA}\ st{\isachardot}{\kern0pt}\ {\isacharparenleft}{\kern0pt}{\isasymtau}\ {\isasymTurnstile}\ {\isacharparenleft}{\kern0pt}ABSSensor\ {\isachardot}{\kern0pt}allInstances{\isacharat}{\kern0pt}pre{\isacharparenleft}{\kern0pt}{\isacharparenright}{\kern0pt}{\isacharminus}{\kern0pt}{\isachargreater}{\kern0pt}forAll\isactrlsub S\isactrlsub e\isactrlsub t{\isacharparenleft}{\kern0pt}X\ {\isacharbar}{\kern0pt}\ X\ {\isachardot}{\kern0pt}oclIsTypeOf{\isacharparenleft}{\kern0pt}ABSSensor{\isacharparenright}{\kern0pt}{\isacharparenright}{\kern0pt}{\isacharparenright}{\kern0pt}{\isacharparenright}{\kern0pt}{\isachardoublequoteclose}\isadelimproof
\endisadelimproof
\isanewline}%
\SNIP{lemma:ABSSensor-allInstances-at-pre-oclIsTypeOfABSSensor1-2}{%
\isadelimproof
\ \ \endisadelimproof
\isatagproof
\isakeywordONE{unfolding}\isamarkupfalse%
\ OclAllInstances{\isacharunderscore}{\kern0pt}at{\isacharunderscore}{\kern0pt}pre{\isacharunderscore}{\kern0pt}def%
\endisatagproof
\isanewline}%
\SNIP{lemma:ABSSensor-allInstances-at-pre-oclIsTypeOfABSSensor1-3}{%
\isatagproof
\ \ \isakeywordONE{by}\isamarkupfalse%
{\isacharparenleft}{\kern0pt}rule\ ABSSensor{\isacharunderscore}{\kern0pt}allInstances{\isacharunderscore}{\kern0pt}generic{\isacharunderscore}{\kern0pt}oclIsTypeOf\isactrlsub A\isactrlsub B\isactrlsub S\isactrlsub S\isactrlsub e\isactrlsub n\isactrlsub s\isactrlsub o\isactrlsub r{\isadigit{1}}{\isacharcomma}{\kern0pt}\ simp{\isacharparenright}{\kern0pt}\endisatagproof
\isadelimproof
\endisadelimproof
}%
\SNIP{lemma:BrakeCaliper-allInstances-at-pre-oclIsTypeOfBrakeCaliper1-0}{%
\setisabellecontext{Brake{\isacharunderscore}{\kern0pt}System}%
\isakeywordONE{lemma}\isamarkupfalse%
\ BrakeCaliper{\isacharunderscore}{\kern0pt}allInstances{\isacharunderscore}{\kern0pt}at{\isacharunderscore}{\kern0pt}pre{\isacharunderscore}{\kern0pt}oclIsTypeOf\isactrlsub B\isactrlsub r\isactrlsub a\isactrlsub k\isactrlsub e\isactrlsub C\isactrlsub a\isactrlsub l\isactrlsub i\isactrlsub p\isactrlsub e\isactrlsub r{\isadigit{1}}{\isacharcolon}{\kern0pt}\isanewline}%
\SNIP{lemma:BrakeCaliper-allInstances-at-pre-oclIsTypeOfBrakeCaliper1-1}{%
\ \ {\isachardoublequoteopen}{\isasymexists}\ {\isasymtau}\ {\isacharcolon}{\kern0pt}{\isacharcolon}{\kern0pt}\ {\isasymAA}\ st{\isachardot}{\kern0pt}\isanewline}%
\SNIP{lemma:BrakeCaliper-allInstances-at-pre-oclIsTypeOfBrakeCaliper1-2}{%
\ \ \ \ {\isacharparenleft}{\kern0pt}{\isasymtau}\ {\isasymTurnstile}\ {\isacharparenleft}{\kern0pt}BrakeCaliper\ {\isachardot}{\kern0pt}allInstances{\isacharat}{\kern0pt}pre{\isacharparenleft}{\kern0pt}{\isacharparenright}{\kern0pt}{\isacharminus}{\kern0pt}{\isachargreater}{\kern0pt}forAll\isactrlsub S\isactrlsub e\isactrlsub t{\isacharparenleft}{\kern0pt}X\ {\isacharbar}{\kern0pt}\ X\ {\isachardot}{\kern0pt}oclIsTypeOf{\isacharparenleft}{\kern0pt}BrakeCaliper{\isacharparenright}{\kern0pt}{\isacharparenright}{\kern0pt}{\isacharparenright}{\kern0pt}{\isacharparenright}{\kern0pt}{\isachardoublequoteclose}\isadelimproof
\endisadelimproof
\isanewline}%
\SNIP{lemma:BrakeCaliper-allInstances-at-pre-oclIsTypeOfBrakeCaliper1-3}{%
\isadelimproof
\ \ \endisadelimproof
\isatagproof
\isakeywordONE{unfolding}\isamarkupfalse%
\ OclAllInstances{\isacharunderscore}{\kern0pt}at{\isacharunderscore}{\kern0pt}pre{\isacharunderscore}{\kern0pt}def%
\endisatagproof
\isanewline}%
\SNIP{lemma:BrakeCaliper-allInstances-at-pre-oclIsTypeOfBrakeCaliper1-4}{%
\isatagproof
\ \ \isakeywordONE{by}\isamarkupfalse%
{\isacharparenleft}{\kern0pt}rule\ BrakeCaliper{\isacharunderscore}{\kern0pt}allInstances{\isacharunderscore}{\kern0pt}generic{\isacharunderscore}{\kern0pt}oclIsTypeOf\isactrlsub B\isactrlsub r\isactrlsub a\isactrlsub k\isactrlsub e\isactrlsub C\isactrlsub a\isactrlsub l\isactrlsub i\isactrlsub p\isactrlsub e\isactrlsub r{\isadigit{1}}{\isacharcomma}{\kern0pt}\ simp{\isacharparenright}{\kern0pt}\endisatagproof
\isadelimproof
\endisadelimproof
}%
\SNIP{lemma:BrakeHose-allInstances-at-pre-oclIsTypeOfBrakeHose1-0}{%
\setisabellecontext{Brake{\isacharunderscore}{\kern0pt}System}%
\isakeywordONE{lemma}\isamarkupfalse%
\ BrakeHose{\isacharunderscore}{\kern0pt}allInstances{\isacharunderscore}{\kern0pt}at{\isacharunderscore}{\kern0pt}pre{\isacharunderscore}{\kern0pt}oclIsTypeOf\isactrlsub B\isactrlsub r\isactrlsub a\isactrlsub k\isactrlsub e\isactrlsub H\isactrlsub o\isactrlsub s\isactrlsub e{\isadigit{1}}{\isacharcolon}{\kern0pt}\isanewline}%
\SNIP{lemma:BrakeHose-allInstances-at-pre-oclIsTypeOfBrakeHose1-1}{%
\ \ {\isachardoublequoteopen}{\isasymexists}\ {\isasymtau}\ {\isacharcolon}{\kern0pt}{\isacharcolon}{\kern0pt}\ {\isasymAA}\ st{\isachardot}{\kern0pt}\ {\isacharparenleft}{\kern0pt}{\isasymtau}\ {\isasymTurnstile}\ {\isacharparenleft}{\kern0pt}BrakeHose\ {\isachardot}{\kern0pt}allInstances{\isacharat}{\kern0pt}pre{\isacharparenleft}{\kern0pt}{\isacharparenright}{\kern0pt}{\isacharminus}{\kern0pt}{\isachargreater}{\kern0pt}forAll\isactrlsub S\isactrlsub e\isactrlsub t{\isacharparenleft}{\kern0pt}X\ {\isacharbar}{\kern0pt}\ X\ {\isachardot}{\kern0pt}oclIsTypeOf{\isacharparenleft}{\kern0pt}BrakeHose{\isacharparenright}{\kern0pt}{\isacharparenright}{\kern0pt}{\isacharparenright}{\kern0pt}{\isacharparenright}{\kern0pt}{\isachardoublequoteclose}\isadelimproof
\endisadelimproof
\isanewline}%
\SNIP{lemma:BrakeHose-allInstances-at-pre-oclIsTypeOfBrakeHose1-2}{%
\isadelimproof
\ \ \endisadelimproof
\isatagproof
\isakeywordONE{unfolding}\isamarkupfalse%
\ OclAllInstances{\isacharunderscore}{\kern0pt}at{\isacharunderscore}{\kern0pt}pre{\isacharunderscore}{\kern0pt}def%
\endisatagproof
\isanewline}%
\SNIP{lemma:BrakeHose-allInstances-at-pre-oclIsTypeOfBrakeHose1-3}{%
\isatagproof
\ \ \isakeywordONE{by}\isamarkupfalse%
{\isacharparenleft}{\kern0pt}rule\ BrakeHose{\isacharunderscore}{\kern0pt}allInstances{\isacharunderscore}{\kern0pt}generic{\isacharunderscore}{\kern0pt}oclIsTypeOf\isactrlsub B\isactrlsub r\isactrlsub a\isactrlsub k\isactrlsub e\isactrlsub H\isactrlsub o\isactrlsub s\isactrlsub e{\isadigit{1}}{\isacharcomma}{\kern0pt}\ simp{\isacharparenright}{\kern0pt}\endisatagproof
\isadelimproof
\endisadelimproof
}%
\SNIP{lemma:BrakeDisk-allInstances-at-pre-oclIsTypeOfBrakeDisk1-0}{%
\setisabellecontext{Brake{\isacharunderscore}{\kern0pt}System}%
\isakeywordONE{lemma}\isamarkupfalse%
\ BrakeDisk{\isacharunderscore}{\kern0pt}allInstances{\isacharunderscore}{\kern0pt}at{\isacharunderscore}{\kern0pt}pre{\isacharunderscore}{\kern0pt}oclIsTypeOf\isactrlsub B\isactrlsub r\isactrlsub a\isactrlsub k\isactrlsub e\isactrlsub D\isactrlsub i\isactrlsub s\isactrlsub k{\isadigit{1}}{\isacharcolon}{\kern0pt}\isanewline}%
\SNIP{lemma:BrakeDisk-allInstances-at-pre-oclIsTypeOfBrakeDisk1-1}{%
\ \ {\isachardoublequoteopen}{\isasymexists}\ {\isasymtau}\ {\isacharcolon}{\kern0pt}{\isacharcolon}{\kern0pt}\ {\isasymAA}\ st{\isachardot}{\kern0pt}\ {\isacharparenleft}{\kern0pt}{\isasymtau}\ {\isasymTurnstile}\ {\isacharparenleft}{\kern0pt}BrakeDisk\ {\isachardot}{\kern0pt}allInstances{\isacharat}{\kern0pt}pre{\isacharparenleft}{\kern0pt}{\isacharparenright}{\kern0pt}{\isacharminus}{\kern0pt}{\isachargreater}{\kern0pt}forAll\isactrlsub S\isactrlsub e\isactrlsub t{\isacharparenleft}{\kern0pt}X\ {\isacharbar}{\kern0pt}\ X\ {\isachardot}{\kern0pt}oclIsTypeOf{\isacharparenleft}{\kern0pt}BrakeDisk{\isacharparenright}{\kern0pt}{\isacharparenright}{\kern0pt}{\isacharparenright}{\kern0pt}{\isacharparenright}{\kern0pt}{\isachardoublequoteclose}\isadelimproof
\endisadelimproof
\isanewline}%
\SNIP{lemma:BrakeDisk-allInstances-at-pre-oclIsTypeOfBrakeDisk1-2}{%
\isadelimproof
\ \ \endisadelimproof
\isatagproof
\isakeywordONE{unfolding}\isamarkupfalse%
\ OclAllInstances{\isacharunderscore}{\kern0pt}at{\isacharunderscore}{\kern0pt}pre{\isacharunderscore}{\kern0pt}def%
\endisatagproof
\isanewline}%
\SNIP{lemma:BrakeDisk-allInstances-at-pre-oclIsTypeOfBrakeDisk1-3}{%
\isatagproof
\ \ \isakeywordONE{by}\isamarkupfalse%
{\isacharparenleft}{\kern0pt}rule\ BrakeDisk{\isacharunderscore}{\kern0pt}allInstances{\isacharunderscore}{\kern0pt}generic{\isacharunderscore}{\kern0pt}oclIsTypeOf\isactrlsub B\isactrlsub r\isactrlsub a\isactrlsub k\isactrlsub e\isactrlsub D\isactrlsub i\isactrlsub s\isactrlsub k{\isadigit{1}}{\isacharcomma}{\kern0pt}\ simp{\isacharparenright}{\kern0pt}\endisatagproof
\isadelimproof
\endisadelimproof
}%
\SNIP{lemma:BrakePad-allInstances-at-pre-oclIsTypeOfBrakePad1-0}{%
\setisabellecontext{Brake{\isacharunderscore}{\kern0pt}System}%
\isakeywordONE{lemma}\isamarkupfalse%
\ BrakePad{\isacharunderscore}{\kern0pt}allInstances{\isacharunderscore}{\kern0pt}at{\isacharunderscore}{\kern0pt}pre{\isacharunderscore}{\kern0pt}oclIsTypeOf\isactrlsub B\isactrlsub r\isactrlsub a\isactrlsub k\isactrlsub e\isactrlsub P\isactrlsub a\isactrlsub d{\isadigit{1}}{\isacharcolon}{\kern0pt}\isanewline}%
\SNIP{lemma:BrakePad-allInstances-at-pre-oclIsTypeOfBrakePad1-1}{%
\ \ {\isachardoublequoteopen}{\isasymexists}\ {\isasymtau}\ {\isacharcolon}{\kern0pt}{\isacharcolon}{\kern0pt}\ {\isasymAA}\ st{\isachardot}{\kern0pt}\ {\isacharparenleft}{\kern0pt}{\isasymtau}\ {\isasymTurnstile}\ {\isacharparenleft}{\kern0pt}BrakePad\ {\isachardot}{\kern0pt}allInstances{\isacharat}{\kern0pt}pre{\isacharparenleft}{\kern0pt}{\isacharparenright}{\kern0pt}{\isacharminus}{\kern0pt}{\isachargreater}{\kern0pt}forAll\isactrlsub S\isactrlsub e\isactrlsub t{\isacharparenleft}{\kern0pt}X\ {\isacharbar}{\kern0pt}\ X\ {\isachardot}{\kern0pt}oclIsTypeOf{\isacharparenleft}{\kern0pt}BrakePad{\isacharparenright}{\kern0pt}{\isacharparenright}{\kern0pt}{\isacharparenright}{\kern0pt}{\isacharparenright}{\kern0pt}{\isachardoublequoteclose}\isadelimproof
\endisadelimproof
\isanewline}%
\SNIP{lemma:BrakePad-allInstances-at-pre-oclIsTypeOfBrakePad1-2}{%
\isadelimproof
\ \ \endisadelimproof
\isatagproof
\isakeywordONE{unfolding}\isamarkupfalse%
\ OclAllInstances{\isacharunderscore}{\kern0pt}at{\isacharunderscore}{\kern0pt}pre{\isacharunderscore}{\kern0pt}def%
\endisatagproof
\isanewline}%
\SNIP{lemma:BrakePad-allInstances-at-pre-oclIsTypeOfBrakePad1-3}{%
\isatagproof
\ \ \isakeywordONE{by}\isamarkupfalse%
{\isacharparenleft}{\kern0pt}rule\ BrakePad{\isacharunderscore}{\kern0pt}allInstances{\isacharunderscore}{\kern0pt}generic{\isacharunderscore}{\kern0pt}oclIsTypeOf\isactrlsub B\isactrlsub r\isactrlsub a\isactrlsub k\isactrlsub e\isactrlsub P\isactrlsub a\isactrlsub d{\isadigit{1}}{\isacharcomma}{\kern0pt}\ simp{\isacharparenright}{\kern0pt}\endisatagproof
\isadelimproof
\endisadelimproof
}%
\SNIP{lemma:CAD-Model-allInstances-at-pre-oclIsTypeOfCAD-Model1-0}{%
\setisabellecontext{Brake{\isacharunderscore}{\kern0pt}System}%
\isakeywordONE{lemma}\isamarkupfalse%
\ CAD{\isacharunderscore}{\kern0pt}Model{\isacharunderscore}{\kern0pt}allInstances{\isacharunderscore}{\kern0pt}at{\isacharunderscore}{\kern0pt}pre{\isacharunderscore}{\kern0pt}oclIsTypeOf\isactrlsub C\isactrlsub A\isactrlsub D\isactrlsub {\isacharunderscore}{\kern0pt}\isactrlsub M\isactrlsub o\isactrlsub d\isactrlsub e\isactrlsub l{\isadigit{1}}{\isacharcolon}{\kern0pt}\isanewline}%
\SNIP{lemma:CAD-Model-allInstances-at-pre-oclIsTypeOfCAD-Model1-1}{%
\ \ {\isachardoublequoteopen}{\isasymexists}\ {\isasymtau}\ {\isacharcolon}{\kern0pt}{\isacharcolon}{\kern0pt}\ {\isasymAA}\ st{\isachardot}{\kern0pt}\ {\isacharparenleft}{\kern0pt}{\isasymtau}\ {\isasymTurnstile}\ {\isacharparenleft}{\kern0pt}CAD{\isacharunderscore}{\kern0pt}Model\ {\isachardot}{\kern0pt}allInstances{\isacharat}{\kern0pt}pre{\isacharparenleft}{\kern0pt}{\isacharparenright}{\kern0pt}{\isacharminus}{\kern0pt}{\isachargreater}{\kern0pt}forAll\isactrlsub S\isactrlsub e\isactrlsub t{\isacharparenleft}{\kern0pt}X\ {\isacharbar}{\kern0pt}\ X\ {\isachardot}{\kern0pt}oclIsTypeOf{\isacharparenleft}{\kern0pt}CAD{\isacharunderscore}{\kern0pt}Model{\isacharparenright}{\kern0pt}{\isacharparenright}{\kern0pt}{\isacharparenright}{\kern0pt}{\isacharparenright}{\kern0pt}{\isachardoublequoteclose}\isadelimproof
\endisadelimproof
\isanewline}%
\SNIP{lemma:CAD-Model-allInstances-at-pre-oclIsTypeOfCAD-Model1-2}{%
\isadelimproof
\ \ \endisadelimproof
\isatagproof
\isakeywordONE{unfolding}\isamarkupfalse%
\ OclAllInstances{\isacharunderscore}{\kern0pt}at{\isacharunderscore}{\kern0pt}pre{\isacharunderscore}{\kern0pt}def%
\endisatagproof
\isanewline}%
\SNIP{lemma:CAD-Model-allInstances-at-pre-oclIsTypeOfCAD-Model1-3}{%
\isatagproof
\ \ \isakeywordONE{by}\isamarkupfalse%
{\isacharparenleft}{\kern0pt}rule\ CAD{\isacharunderscore}{\kern0pt}Model{\isacharunderscore}{\kern0pt}allInstances{\isacharunderscore}{\kern0pt}generic{\isacharunderscore}{\kern0pt}oclIsTypeOf\isactrlsub C\isactrlsub A\isactrlsub D\isactrlsub {\isacharunderscore}{\kern0pt}\isactrlsub M\isactrlsub o\isactrlsub d\isactrlsub e\isactrlsub l{\isadigit{1}}{\isacharcomma}{\kern0pt}\ simp{\isacharparenright}{\kern0pt}\endisatagproof
\isadelimproof
\endisadelimproof
}%
\SNIP{lemma:Namespace-allInstances-at-pre-oclIsTypeOfNamespace1-0}{%
\setisabellecontext{Brake{\isacharunderscore}{\kern0pt}System}%
\isakeywordONE{lemma}\isamarkupfalse%
\ Namespace{\isacharunderscore}{\kern0pt}allInstances{\isacharunderscore}{\kern0pt}at{\isacharunderscore}{\kern0pt}pre{\isacharunderscore}{\kern0pt}oclIsTypeOf\isactrlsub N\isactrlsub a\isactrlsub m\isactrlsub e\isactrlsub s\isactrlsub p\isactrlsub a\isactrlsub c\isactrlsub e{\isadigit{1}}{\isacharcolon}{\kern0pt}\isanewline}%
\SNIP{lemma:Namespace-allInstances-at-pre-oclIsTypeOfNamespace1-1}{%
\ \ {\isachardoublequoteopen}{\isasymexists}\ {\isasymtau}\ {\isacharcolon}{\kern0pt}{\isacharcolon}{\kern0pt}\ {\isasymAA}\ st{\isachardot}{\kern0pt}\ {\isacharparenleft}{\kern0pt}{\isasymtau}\ {\isasymTurnstile}\ {\isacharparenleft}{\kern0pt}Namespace\ {\isachardot}{\kern0pt}allInstances{\isacharat}{\kern0pt}pre{\isacharparenleft}{\kern0pt}{\isacharparenright}{\kern0pt}{\isacharminus}{\kern0pt}{\isachargreater}{\kern0pt}forAll\isactrlsub S\isactrlsub e\isactrlsub t{\isacharparenleft}{\kern0pt}X\ {\isacharbar}{\kern0pt}\ X\ {\isachardot}{\kern0pt}oclIsTypeOf{\isacharparenleft}{\kern0pt}Namespace{\isacharparenright}{\kern0pt}{\isacharparenright}{\kern0pt}{\isacharparenright}{\kern0pt}{\isacharparenright}{\kern0pt}{\isachardoublequoteclose}\isadelimproof
\endisadelimproof
\isanewline}%
\SNIP{lemma:Namespace-allInstances-at-pre-oclIsTypeOfNamespace1-2}{%
\isadelimproof
\ \ \endisadelimproof
\isatagproof
\isakeywordONE{unfolding}\isamarkupfalse%
\ OclAllInstances{\isacharunderscore}{\kern0pt}at{\isacharunderscore}{\kern0pt}pre{\isacharunderscore}{\kern0pt}def%
\endisatagproof
\isanewline}%
\SNIP{lemma:Namespace-allInstances-at-pre-oclIsTypeOfNamespace1-3}{%
\isatagproof
\ \ \isakeywordONE{by}\isamarkupfalse%
{\isacharparenleft}{\kern0pt}rule\ Namespace{\isacharunderscore}{\kern0pt}allInstances{\isacharunderscore}{\kern0pt}generic{\isacharunderscore}{\kern0pt}oclIsTypeOf\isactrlsub N\isactrlsub a\isactrlsub m\isactrlsub e\isactrlsub s\isactrlsub p\isactrlsub a\isactrlsub c\isactrlsub e{\isadigit{1}}{\isacharcomma}{\kern0pt}\ simp{\isacharparenright}{\kern0pt}\endisatagproof
\isadelimproof
\endisadelimproof
}%
\SNIP{lemma:Parameter-allInstances-at-pre-oclIsTypeOfParameter1-0}{%
\setisabellecontext{Brake{\isacharunderscore}{\kern0pt}System}%
\isakeywordONE{lemma}\isamarkupfalse%
\ Parameter{\isacharunderscore}{\kern0pt}allInstances{\isacharunderscore}{\kern0pt}at{\isacharunderscore}{\kern0pt}pre{\isacharunderscore}{\kern0pt}oclIsTypeOf\isactrlsub P\isactrlsub a\isactrlsub r\isactrlsub a\isactrlsub m\isactrlsub e\isactrlsub t\isactrlsub e\isactrlsub r{\isadigit{1}}{\isacharcolon}{\kern0pt}\isanewline}%
\SNIP{lemma:Parameter-allInstances-at-pre-oclIsTypeOfParameter1-1}{%
\ \ {\isachardoublequoteopen}{\isasymexists}\ {\isasymtau}\ {\isacharcolon}{\kern0pt}{\isacharcolon}{\kern0pt}\ {\isasymAA}\ st{\isachardot}{\kern0pt}\ {\isacharparenleft}{\kern0pt}{\isasymtau}\ {\isasymTurnstile}\ {\isacharparenleft}{\kern0pt}Parameter\ {\isachardot}{\kern0pt}allInstances{\isacharat}{\kern0pt}pre{\isacharparenleft}{\kern0pt}{\isacharparenright}{\kern0pt}{\isacharminus}{\kern0pt}{\isachargreater}{\kern0pt}forAll\isactrlsub S\isactrlsub e\isactrlsub t{\isacharparenleft}{\kern0pt}X\ {\isacharbar}{\kern0pt}\ X\ {\isachardot}{\kern0pt}oclIsTypeOf{\isacharparenleft}{\kern0pt}Parameter{\isacharparenright}{\kern0pt}{\isacharparenright}{\kern0pt}{\isacharparenright}{\kern0pt}{\isacharparenright}{\kern0pt}{\isachardoublequoteclose}\isadelimproof
\endisadelimproof
\isanewline}%
\SNIP{lemma:Parameter-allInstances-at-pre-oclIsTypeOfParameter1-2}{%
\isadelimproof
\ \ \endisadelimproof
\isatagproof
\isakeywordONE{unfolding}\isamarkupfalse%
\ OclAllInstances{\isacharunderscore}{\kern0pt}at{\isacharunderscore}{\kern0pt}pre{\isacharunderscore}{\kern0pt}def%
\endisatagproof
\isanewline}%
\SNIP{lemma:Parameter-allInstances-at-pre-oclIsTypeOfParameter1-3}{%
\isatagproof
\ \ \isakeywordONE{by}\isamarkupfalse%
{\isacharparenleft}{\kern0pt}rule\ Parameter{\isacharunderscore}{\kern0pt}allInstances{\isacharunderscore}{\kern0pt}generic{\isacharunderscore}{\kern0pt}oclIsTypeOf\isactrlsub P\isactrlsub a\isactrlsub r\isactrlsub a\isactrlsub m\isactrlsub e\isactrlsub t\isactrlsub e\isactrlsub r{\isadigit{1}}{\isacharcomma}{\kern0pt}\ simp{\isacharparenright}{\kern0pt}\endisatagproof
\isadelimproof
\endisadelimproof
}%
\SNIP{lemma:NumericParameter-allInstances-at-pre-oclIsTypeOfNumericParameter1-0}{%
\setisabellecontext{Brake{\isacharunderscore}{\kern0pt}System}%
\isakeywordONE{lemma}\isamarkupfalse%
\ NumericParameter{\isacharunderscore}{\kern0pt}allInstances{\isacharunderscore}{\kern0pt}at{\isacharunderscore}{\kern0pt}pre{\isacharunderscore}{\kern0pt}oclIsTypeOf\isactrlsub N\isactrlsub u\isactrlsub m\isactrlsub e\isactrlsub r\isactrlsub i\isactrlsub c\isactrlsub P\isactrlsub a\isactrlsub r\isactrlsub a\isactrlsub m\isactrlsub e\isactrlsub t\isactrlsub e\isactrlsub r{\isadigit{1}}{\isacharcolon}{\kern0pt}\isanewline}%
\SNIP{lemma:NumericParameter-allInstances-at-pre-oclIsTypeOfNumericParameter1-1}{%
\ \ {\isachardoublequoteopen}{\isasymexists}\ {\isasymtau}\ {\isacharcolon}{\kern0pt}{\isacharcolon}{\kern0pt}\ {\isasymAA}\ st{\isachardot}{\kern0pt}\isanewline}%
\SNIP{lemma:NumericParameter-allInstances-at-pre-oclIsTypeOfNumericParameter1-2}{%
\ \ \ \ {\isacharparenleft}{\kern0pt}{\isasymtau}\ {\isasymTurnstile}\ {\isacharparenleft}{\kern0pt}NumericParameter\ {\isachardot}{\kern0pt}allInstances{\isacharat}{\kern0pt}pre{\isacharparenleft}{\kern0pt}{\isacharparenright}{\kern0pt}{\isacharminus}{\kern0pt}{\isachargreater}{\kern0pt}forAll\isactrlsub S\isactrlsub e\isactrlsub t{\isacharparenleft}{\kern0pt}X\ {\isacharbar}{\kern0pt}\ X\ {\isachardot}{\kern0pt}oclIsTypeOf{\isacharparenleft}{\kern0pt}NumericParameter{\isacharparenright}{\kern0pt}{\isacharparenright}{\kern0pt}{\isacharparenright}{\kern0pt}{\isacharparenright}{\kern0pt}{\isachardoublequoteclose}\isadelimproof
\endisadelimproof
\isanewline}%
\SNIP{lemma:NumericParameter-allInstances-at-pre-oclIsTypeOfNumericParameter1-3}{%
\isadelimproof
\ \ \endisadelimproof
\isatagproof
\isakeywordONE{unfolding}\isamarkupfalse%
\ OclAllInstances{\isacharunderscore}{\kern0pt}at{\isacharunderscore}{\kern0pt}pre{\isacharunderscore}{\kern0pt}def%
\endisatagproof
\isanewline}%
\SNIP{lemma:NumericParameter-allInstances-at-pre-oclIsTypeOfNumericParameter1-4}{%
\isatagproof
\ \ \isakeywordONE{by}\isamarkupfalse%
{\isacharparenleft}{\kern0pt}rule\ NumericParameter{\isacharunderscore}{\kern0pt}allInstances{\isacharunderscore}{\kern0pt}generic{\isacharunderscore}{\kern0pt}oclIsTypeOf\isactrlsub N\isactrlsub u\isactrlsub m\isactrlsub e\isactrlsub r\isactrlsub i\isactrlsub c\isactrlsub P\isactrlsub a\isactrlsub r\isactrlsub a\isactrlsub m\isactrlsub e\isactrlsub t\isactrlsub e\isactrlsub r{\isadigit{1}}{\isacharcomma}{\kern0pt}%
\endisatagproof
\isanewline}%
\SNIP{lemma:NumericParameter-allInstances-at-pre-oclIsTypeOfNumericParameter1-5}{%
\isatagproof
\ \ \ \ \ \ simp{\isacharparenright}{\kern0pt}\endisatagproof
\isadelimproof
\endisadelimproof
}%
\SNIP{lemma:StringParameter-allInstances-at-pre-oclIsTypeOfStringParameter1-0}{%
\setisabellecontext{Brake{\isacharunderscore}{\kern0pt}System}%
\isakeywordONE{lemma}\isamarkupfalse%
\ StringParameter{\isacharunderscore}{\kern0pt}allInstances{\isacharunderscore}{\kern0pt}at{\isacharunderscore}{\kern0pt}pre{\isacharunderscore}{\kern0pt}oclIsTypeOf\isactrlsub S\isactrlsub t\isactrlsub r\isactrlsub i\isactrlsub n\isactrlsub g\isactrlsub P\isactrlsub a\isactrlsub r\isactrlsub a\isactrlsub m\isactrlsub e\isactrlsub t\isactrlsub e\isactrlsub r{\isadigit{1}}{\isacharcolon}{\kern0pt}\isanewline}%
\SNIP{lemma:StringParameter-allInstances-at-pre-oclIsTypeOfStringParameter1-1}{%
\ \ {\isachardoublequoteopen}{\isasymexists}\ {\isasymtau}\ {\isacharcolon}{\kern0pt}{\isacharcolon}{\kern0pt}\ {\isasymAA}\ st{\isachardot}{\kern0pt}\isanewline}%
\SNIP{lemma:StringParameter-allInstances-at-pre-oclIsTypeOfStringParameter1-2}{%
\ \ \ \ {\isacharparenleft}{\kern0pt}{\isasymtau}\ {\isasymTurnstile}\ {\isacharparenleft}{\kern0pt}StringParameter\ {\isachardot}{\kern0pt}allInstances{\isacharat}{\kern0pt}pre{\isacharparenleft}{\kern0pt}{\isacharparenright}{\kern0pt}{\isacharminus}{\kern0pt}{\isachargreater}{\kern0pt}forAll\isactrlsub S\isactrlsub e\isactrlsub t{\isacharparenleft}{\kern0pt}X\ {\isacharbar}{\kern0pt}\ X\ {\isachardot}{\kern0pt}oclIsTypeOf{\isacharparenleft}{\kern0pt}StringParameter{\isacharparenright}{\kern0pt}{\isacharparenright}{\kern0pt}{\isacharparenright}{\kern0pt}{\isacharparenright}{\kern0pt}{\isachardoublequoteclose}\isadelimproof
\endisadelimproof
\isanewline}%
\SNIP{lemma:StringParameter-allInstances-at-pre-oclIsTypeOfStringParameter1-3}{%
\isadelimproof
\ \ \endisadelimproof
\isatagproof
\isakeywordONE{unfolding}\isamarkupfalse%
\ OclAllInstances{\isacharunderscore}{\kern0pt}at{\isacharunderscore}{\kern0pt}pre{\isacharunderscore}{\kern0pt}def%
\endisatagproof
\isanewline}%
\SNIP{lemma:StringParameter-allInstances-at-pre-oclIsTypeOfStringParameter1-4}{%
\isatagproof
\ \ \isakeywordONE{by}\isamarkupfalse%
{\isacharparenleft}{\kern0pt}rule\ StringParameter{\isacharunderscore}{\kern0pt}allInstances{\isacharunderscore}{\kern0pt}generic{\isacharunderscore}{\kern0pt}oclIsTypeOf\isactrlsub S\isactrlsub t\isactrlsub r\isactrlsub i\isactrlsub n\isactrlsub g\isactrlsub P\isactrlsub a\isactrlsub r\isactrlsub a\isactrlsub m\isactrlsub e\isactrlsub t\isactrlsub e\isactrlsub r{\isadigit{1}}{\isacharcomma}{\kern0pt}\ simp{\isacharparenright}{\kern0pt}\endisatagproof
\isadelimproof
\endisadelimproof
}%
\SNIP{lemma:BooleanParameter-allInstances-at-pre-oclIsTypeOfBooleanParameter1-0}{%
\setisabellecontext{Brake{\isacharunderscore}{\kern0pt}System}%
\isakeywordONE{lemma}\isamarkupfalse%
\ BooleanParameter{\isacharunderscore}{\kern0pt}allInstances{\isacharunderscore}{\kern0pt}at{\isacharunderscore}{\kern0pt}pre{\isacharunderscore}{\kern0pt}oclIsTypeOf\isactrlsub B\isactrlsub o\isactrlsub o\isactrlsub l\isactrlsub e\isactrlsub a\isactrlsub n\isactrlsub P\isactrlsub a\isactrlsub r\isactrlsub a\isactrlsub m\isactrlsub e\isactrlsub t\isactrlsub e\isactrlsub r{\isadigit{1}}{\isacharcolon}{\kern0pt}\isanewline}%
\SNIP{lemma:BooleanParameter-allInstances-at-pre-oclIsTypeOfBooleanParameter1-1}{%
\ \ {\isachardoublequoteopen}{\isasymexists}\ {\isasymtau}\ {\isacharcolon}{\kern0pt}{\isacharcolon}{\kern0pt}\ {\isasymAA}\ st{\isachardot}{\kern0pt}\isanewline}%
\SNIP{lemma:BooleanParameter-allInstances-at-pre-oclIsTypeOfBooleanParameter1-2}{%
\ \ \ \ {\isacharparenleft}{\kern0pt}{\isasymtau}\ {\isasymTurnstile}\ {\isacharparenleft}{\kern0pt}BooleanParameter\ {\isachardot}{\kern0pt}allInstances{\isacharat}{\kern0pt}pre{\isacharparenleft}{\kern0pt}{\isacharparenright}{\kern0pt}{\isacharminus}{\kern0pt}{\isachargreater}{\kern0pt}forAll\isactrlsub S\isactrlsub e\isactrlsub t{\isacharparenleft}{\kern0pt}X\ {\isacharbar}{\kern0pt}\ X\ {\isachardot}{\kern0pt}oclIsTypeOf{\isacharparenleft}{\kern0pt}BooleanParameter{\isacharparenright}{\kern0pt}{\isacharparenright}{\kern0pt}{\isacharparenright}{\kern0pt}{\isacharparenright}{\kern0pt}{\isachardoublequoteclose}\isadelimproof
\endisadelimproof
\isanewline}%
\SNIP{lemma:BooleanParameter-allInstances-at-pre-oclIsTypeOfBooleanParameter1-3}{%
\isadelimproof
\ \ \endisadelimproof
\isatagproof
\isakeywordONE{unfolding}\isamarkupfalse%
\ OclAllInstances{\isacharunderscore}{\kern0pt}at{\isacharunderscore}{\kern0pt}pre{\isacharunderscore}{\kern0pt}def%
\endisatagproof
\isanewline}%
\SNIP{lemma:BooleanParameter-allInstances-at-pre-oclIsTypeOfBooleanParameter1-4}{%
\isatagproof
\ \ \isakeywordONE{by}\isamarkupfalse%
{\isacharparenleft}{\kern0pt}rule\ BooleanParameter{\isacharunderscore}{\kern0pt}allInstances{\isacharunderscore}{\kern0pt}generic{\isacharunderscore}{\kern0pt}oclIsTypeOf\isactrlsub B\isactrlsub o\isactrlsub o\isactrlsub l\isactrlsub e\isactrlsub a\isactrlsub n\isactrlsub P\isactrlsub a\isactrlsub r\isactrlsub a\isactrlsub m\isactrlsub e\isactrlsub t\isactrlsub e\isactrlsub r{\isadigit{1}}{\isacharcomma}{\kern0pt}\ simp{\isacharparenright}{\kern0pt}\endisatagproof
\isadelimproof
\endisadelimproof
}%
\SNIP{lemma:BrakeSystem-allInstances-generic-oclIsTypeOfBrakeSystem-0}{%
\setisabellecontext{Brake{\isacharunderscore}{\kern0pt}System}%
\isakeywordONE{lemma}\isamarkupfalse%
\ BrakeSystem{\isacharunderscore}{\kern0pt}allInstances{\isacharunderscore}{\kern0pt}generic{\isacharunderscore}{\kern0pt}oclIsTypeOf\isactrlsub B\isactrlsub r\isactrlsub a\isactrlsub k\isactrlsub e\isactrlsub S\isactrlsub y\isactrlsub s\isactrlsub t\isactrlsub e\isactrlsub m{\isacharcolon}{\kern0pt}\isanewline}%
\SNIP{lemma:BrakeSystem-allInstances-generic-oclIsTypeOfBrakeSystem-1}{%
\ \ \isakeywordTWO{fixes}\isanewline}%
\SNIP{lemma:BrakeSystem-allInstances-generic-oclIsTypeOfBrakeSystem-2}{%
\ \ \ \ {\isasymtau}\ {\isacharcolon}{\kern0pt}{\isacharcolon}{\kern0pt}\ {\isachardoublequoteopen}{\isasymAA}\ st{\isachardoublequoteclose}\ \isakeywordTWO{and}\isanewline}%
\SNIP{lemma:BrakeSystem-allInstances-generic-oclIsTypeOfBrakeSystem-3}{%
\ \ \ \ pre{\isacharunderscore}{\kern0pt}post\ {\isacharcolon}{\kern0pt}{\isacharcolon}{\kern0pt}\ {\isachardoublequoteopen}{\isacharparenleft}{\kern0pt}{\isasymAA}{\isacharcomma}{\kern0pt}\ {\isasymAA}\ state{\isacharparenright}{\kern0pt}\ val{\isachardoublequoteclose}\isanewline}%
\SNIP{lemma:BrakeSystem-allInstances-generic-oclIsTypeOfBrakeSystem-4}{%
\ \ \isakeywordTWO{shows}\ {\isachardoublequoteopen}{\isasymtau}\ {\isasymTurnstile}\isanewline}%
\SNIP{lemma:BrakeSystem-allInstances-generic-oclIsTypeOfBrakeSystem-5}{%
\ \ \ \ {\isacharparenleft}{\kern0pt}{\isacharparenleft}{\kern0pt}OclAllInstances{\isacharunderscore}{\kern0pt}generic\ pre{\isacharunderscore}{\kern0pt}post\ BrakeSystem{\isacharparenright}{\kern0pt}{\isacharminus}{\kern0pt}{\isachargreater}{\kern0pt}forAll\isactrlsub S\isactrlsub e\isactrlsub t{\isacharparenleft}{\kern0pt}X\ {\isacharbar}{\kern0pt}\ X\ {\isachardot}{\kern0pt}oclIsTypeOf{\isacharparenleft}{\kern0pt}BrakeSystem{\isacharparenright}{\kern0pt}{\isacharparenright}{\kern0pt}{\isacharparenright}{\kern0pt}{\isachardoublequoteclose}\isadelimproof
\endisadelimproof
\isanewline}%
\SNIP{lemma:BrakeSystem-allInstances-generic-oclIsTypeOfBrakeSystem-6}{%
\isadelimproof
\ \ \endisadelimproof
\isatagproof
\isakeywordONE{unfolding}\isamarkupfalse%
\ OclAllInstances{\isacharunderscore}{\kern0pt}generic{\isacharunderscore}{\kern0pt}defined{\isacharbrackleft}{\kern0pt}simplified\ OclValid{\isacharunderscore}{\kern0pt}def{\isacharbrackright}{\kern0pt}\ UML{\isacharunderscore}{\kern0pt}Set{\isachardot}{\kern0pt}OclForall{\isacharunderscore}{\kern0pt}def%
\endisatagproof
\isanewline}%
\SNIP{lemma:BrakeSystem-allInstances-generic-oclIsTypeOfBrakeSystem-7}{%
\isatagproof
\ \ \isakeywordONE{unfolding}\isamarkupfalse%
\ OclAllInstances{\isacharunderscore}{\kern0pt}generic{\isacharunderscore}{\kern0pt}def\ OclValid{\isacharunderscore}{\kern0pt}def\ OclIsTypeOf\isactrlsub B\isactrlsub r\isactrlsub a\isactrlsub k\isactrlsub e\isactrlsub S\isactrlsub y\isactrlsub s\isactrlsub t\isactrlsub e\isactrlsub m{\isacharunderscore}{\kern0pt}BrakeSystem%
\endisatagproof
\isanewline}%
\SNIP{lemma:BrakeSystem-allInstances-generic-oclIsTypeOfBrakeSystem-8}{%
\isatagproof
\ \ \isakeywordONE{apply}\isamarkupfalse%
{\isacharparenleft}{\kern0pt}subst\ {\isacharparenleft}{\kern0pt}{\isadigit{1}}\ {\isadigit{2}}\ {\isadigit{3}}{\isacharparenright}{\kern0pt}\ Abs{\isacharunderscore}{\kern0pt}Set\isactrlsub b\isactrlsub a\isactrlsub s\isactrlsub e{\isacharunderscore}{\kern0pt}inverse{\isacharparenright}{\kern0pt}%
\endisatagproof
\isanewline}%
\SNIP{lemma:BrakeSystem-allInstances-generic-oclIsTypeOfBrakeSystem-9}{%
\isatagproof
\ \ \isakeywordONE{by}\isamarkupfalse%
\ {\isacharparenleft}{\kern0pt}simp\ add{\isacharcolon}{\kern0pt}\ bot{\isacharunderscore}{\kern0pt}option{\isacharunderscore}{\kern0pt}def{\isacharcomma}{\kern0pt}\ simp{\isacharparenright}{\kern0pt}\endisatagproof
\isadelimproof
\endisadelimproof
}%
\SNIP{lemma:BrakeComponent-allInstances-generic-oclIsTypeOfBrakeComponent-0}{%
\setisabellecontext{Brake{\isacharunderscore}{\kern0pt}System}%
\isakeywordONE{lemma}\isamarkupfalse%
\ BrakeComponent{\isacharunderscore}{\kern0pt}allInstances{\isacharunderscore}{\kern0pt}generic{\isacharunderscore}{\kern0pt}oclIsTypeOf\isactrlsub B\isactrlsub r\isactrlsub a\isactrlsub k\isactrlsub e\isactrlsub C\isactrlsub o\isactrlsub m\isactrlsub p\isactrlsub o\isactrlsub n\isactrlsub e\isactrlsub n\isactrlsub t{\isacharcolon}{\kern0pt}\isanewline}%
\SNIP{lemma:BrakeComponent-allInstances-generic-oclIsTypeOfBrakeComponent-1}{%
\ \ \isakeywordTWO{fixes}\isanewline}%
\SNIP{lemma:BrakeComponent-allInstances-generic-oclIsTypeOfBrakeComponent-2}{%
\ \ \ \ {\isasymtau}\ {\isacharcolon}{\kern0pt}{\isacharcolon}{\kern0pt}\ {\isachardoublequoteopen}{\isasymAA}\ st{\isachardoublequoteclose}\ \isakeywordTWO{and}\isanewline}%
\SNIP{lemma:BrakeComponent-allInstances-generic-oclIsTypeOfBrakeComponent-3}{%
\ \ \ \ pre{\isacharunderscore}{\kern0pt}post\ {\isacharcolon}{\kern0pt}{\isacharcolon}{\kern0pt}\ {\isachardoublequoteopen}{\isacharparenleft}{\kern0pt}{\isasymAA}{\isacharcomma}{\kern0pt}\ {\isasymAA}\ state{\isacharparenright}{\kern0pt}\ val{\isachardoublequoteclose}\isanewline}%
\SNIP{lemma:BrakeComponent-allInstances-generic-oclIsTypeOfBrakeComponent-4}{%
\ \ \isakeywordTWO{shows}\ {\isachardoublequoteopen}{\isasymtau}\ {\isasymTurnstile}\ {\isacharparenleft}{\kern0pt}{\isacharparenleft}{\kern0pt}OclAllInstances{\isacharunderscore}{\kern0pt}generic\ pre{\isacharunderscore}{\kern0pt}post\ BrakeComponent{\isacharparenright}{\kern0pt}\isanewline}%
\SNIP{lemma:BrakeComponent-allInstances-generic-oclIsTypeOfBrakeComponent-5}{%
\ \ \ \ \ \ \ \ \ \ \ \ \ \ \ \ \ \ {\isacharminus}{\kern0pt}{\isachargreater}{\kern0pt}forAll\isactrlsub S\isactrlsub e\isactrlsub t{\isacharparenleft}{\kern0pt}X\ {\isacharbar}{\kern0pt}\ X\ {\isachardot}{\kern0pt}oclIsTypeOf{\isacharparenleft}{\kern0pt}BrakeComponent{\isacharparenright}{\kern0pt}{\isacharparenright}{\kern0pt}{\isacharparenright}{\kern0pt}{\isachardoublequoteclose}\isadelimproof
\endisadelimproof
\isanewline}%
\SNIP{lemma:BrakeComponent-allInstances-generic-oclIsTypeOfBrakeComponent-6}{%
\isadelimproof
\ \ \endisadelimproof
\isatagproof
\isakeywordONE{unfolding}\isamarkupfalse%
\ OclAllInstances{\isacharunderscore}{\kern0pt}generic{\isacharunderscore}{\kern0pt}defined{\isacharbrackleft}{\kern0pt}simplified\ OclValid{\isacharunderscore}{\kern0pt}def{\isacharbrackright}{\kern0pt}\ UML{\isacharunderscore}{\kern0pt}Set{\isachardot}{\kern0pt}OclForall{\isacharunderscore}{\kern0pt}def%
\endisatagproof
\isanewline}%
\SNIP{lemma:BrakeComponent-allInstances-generic-oclIsTypeOfBrakeComponent-7}{%
\isatagproof
\ \ \isakeywordONE{unfolding}\isamarkupfalse%
\ OclAllInstances{\isacharunderscore}{\kern0pt}generic{\isacharunderscore}{\kern0pt}def\ OclValid{\isacharunderscore}{\kern0pt}def\ OclIsTypeOf\isactrlsub B\isactrlsub r\isactrlsub a\isactrlsub k\isactrlsub e\isactrlsub C\isactrlsub o\isactrlsub m\isactrlsub p\isactrlsub o\isactrlsub n\isactrlsub e\isactrlsub n\isactrlsub t{\isacharunderscore}{\kern0pt}BrakeComponent%
\endisatagproof
\isanewline}%
\SNIP{lemma:BrakeComponent-allInstances-generic-oclIsTypeOfBrakeComponent-8}{%
\isatagproof
\ \ \isakeywordONE{apply}\isamarkupfalse%
{\isacharparenleft}{\kern0pt}subst\ {\isacharparenleft}{\kern0pt}{\isadigit{1}}\ {\isadigit{2}}\ {\isadigit{3}}{\isacharparenright}{\kern0pt}\ Abs{\isacharunderscore}{\kern0pt}Set\isactrlsub b\isactrlsub a\isactrlsub s\isactrlsub e{\isacharunderscore}{\kern0pt}inverse{\isacharparenright}{\kern0pt}%
\endisatagproof
\isanewline}%
\SNIP{lemma:BrakeComponent-allInstances-generic-oclIsTypeOfBrakeComponent-9}{%
\isatagproof
\ \ \isakeywordONE{by}\isamarkupfalse%
\ {\isacharparenleft}{\kern0pt}simp\ add{\isacharcolon}{\kern0pt}\ bot{\isacharunderscore}{\kern0pt}option{\isacharunderscore}{\kern0pt}def{\isacharcomma}{\kern0pt}\ simp{\isacharparenright}{\kern0pt}\endisatagproof
\isadelimproof
\endisadelimproof
}%
\SNIP{lemma:ABSSensor-allInstances-generic-oclIsTypeOfABSSensor-0}{%
\setisabellecontext{Brake{\isacharunderscore}{\kern0pt}System}%
\isakeywordONE{lemma}\isamarkupfalse%
\ ABSSensor{\isacharunderscore}{\kern0pt}allInstances{\isacharunderscore}{\kern0pt}generic{\isacharunderscore}{\kern0pt}oclIsTypeOf\isactrlsub A\isactrlsub B\isactrlsub S\isactrlsub S\isactrlsub e\isactrlsub n\isactrlsub s\isactrlsub o\isactrlsub r{\isacharcolon}{\kern0pt}\isanewline}%
\SNIP{lemma:ABSSensor-allInstances-generic-oclIsTypeOfABSSensor-1}{%
\ \ \isakeywordTWO{fixes}\isanewline}%
\SNIP{lemma:ABSSensor-allInstances-generic-oclIsTypeOfABSSensor-2}{%
\ \ \ \ {\isasymtau}\ {\isacharcolon}{\kern0pt}{\isacharcolon}{\kern0pt}\ {\isachardoublequoteopen}{\isasymAA}\ st{\isachardoublequoteclose}\ \isakeywordTWO{and}\isanewline}%
\SNIP{lemma:ABSSensor-allInstances-generic-oclIsTypeOfABSSensor-3}{%
\ \ \ \ pre{\isacharunderscore}{\kern0pt}post\ {\isacharcolon}{\kern0pt}{\isacharcolon}{\kern0pt}\ {\isachardoublequoteopen}{\isacharparenleft}{\kern0pt}{\isasymAA}{\isacharcomma}{\kern0pt}\ {\isasymAA}\ state{\isacharparenright}{\kern0pt}\ val{\isachardoublequoteclose}\isanewline}%
\SNIP{lemma:ABSSensor-allInstances-generic-oclIsTypeOfABSSensor-4}{%
\ \ \isakeywordTWO{shows}\ {\isachardoublequoteopen}{\isasymtau}\ {\isasymTurnstile}\isanewline}%
\SNIP{lemma:ABSSensor-allInstances-generic-oclIsTypeOfABSSensor-5}{%
\ \ \ \ {\isacharparenleft}{\kern0pt}{\isacharparenleft}{\kern0pt}OclAllInstances{\isacharunderscore}{\kern0pt}generic\ pre{\isacharunderscore}{\kern0pt}post\ ABSSensor{\isacharparenright}{\kern0pt}{\isacharminus}{\kern0pt}{\isachargreater}{\kern0pt}forAll\isactrlsub S\isactrlsub e\isactrlsub t{\isacharparenleft}{\kern0pt}X\ {\isacharbar}{\kern0pt}\ X\ {\isachardot}{\kern0pt}oclIsTypeOf{\isacharparenleft}{\kern0pt}ABSSensor{\isacharparenright}{\kern0pt}{\isacharparenright}{\kern0pt}{\isacharparenright}{\kern0pt}{\isachardoublequoteclose}\isadelimproof
\endisadelimproof
\isanewline}%
\SNIP{lemma:ABSSensor-allInstances-generic-oclIsTypeOfABSSensor-6}{%
\isadelimproof
\ \ \endisadelimproof
\isatagproof
\isakeywordONE{unfolding}\isamarkupfalse%
\ OclAllInstances{\isacharunderscore}{\kern0pt}generic{\isacharunderscore}{\kern0pt}defined{\isacharbrackleft}{\kern0pt}simplified\ OclValid{\isacharunderscore}{\kern0pt}def{\isacharbrackright}{\kern0pt}\ UML{\isacharunderscore}{\kern0pt}Set{\isachardot}{\kern0pt}OclForall{\isacharunderscore}{\kern0pt}def%
\endisatagproof
\isanewline}%
\SNIP{lemma:ABSSensor-allInstances-generic-oclIsTypeOfABSSensor-7}{%
\isatagproof
\ \ \isakeywordONE{unfolding}\isamarkupfalse%
\ OclAllInstances{\isacharunderscore}{\kern0pt}generic{\isacharunderscore}{\kern0pt}def\ OclValid{\isacharunderscore}{\kern0pt}def\ OclIsTypeOf\isactrlsub A\isactrlsub B\isactrlsub S\isactrlsub S\isactrlsub e\isactrlsub n\isactrlsub s\isactrlsub o\isactrlsub r{\isacharunderscore}{\kern0pt}ABSSensor%
\endisatagproof
\isanewline}%
\SNIP{lemma:ABSSensor-allInstances-generic-oclIsTypeOfABSSensor-8}{%
\isatagproof
\ \ \isakeywordONE{apply}\isamarkupfalse%
{\isacharparenleft}{\kern0pt}subst\ {\isacharparenleft}{\kern0pt}{\isadigit{1}}\ {\isadigit{2}}\ {\isadigit{3}}{\isacharparenright}{\kern0pt}\ Abs{\isacharunderscore}{\kern0pt}Set\isactrlsub b\isactrlsub a\isactrlsub s\isactrlsub e{\isacharunderscore}{\kern0pt}inverse{\isacharparenright}{\kern0pt}%
\endisatagproof
\isanewline}%
\SNIP{lemma:ABSSensor-allInstances-generic-oclIsTypeOfABSSensor-9}{%
\isatagproof
\ \ \isakeywordONE{by}\isamarkupfalse%
\ {\isacharparenleft}{\kern0pt}simp\ add{\isacharcolon}{\kern0pt}\ bot{\isacharunderscore}{\kern0pt}option{\isacharunderscore}{\kern0pt}def{\isacharcomma}{\kern0pt}\ simp{\isacharparenright}{\kern0pt}\endisatagproof
\isadelimproof
\endisadelimproof
}%
\SNIP{lemma:BrakeCaliper-allInstances-generic-oclIsTypeOfBrakeCaliper-0}{%
\setisabellecontext{Brake{\isacharunderscore}{\kern0pt}System}%
\isakeywordONE{lemma}\isamarkupfalse%
\ BrakeCaliper{\isacharunderscore}{\kern0pt}allInstances{\isacharunderscore}{\kern0pt}generic{\isacharunderscore}{\kern0pt}oclIsTypeOf\isactrlsub B\isactrlsub r\isactrlsub a\isactrlsub k\isactrlsub e\isactrlsub C\isactrlsub a\isactrlsub l\isactrlsub i\isactrlsub p\isactrlsub e\isactrlsub r{\isacharcolon}{\kern0pt}\isanewline}%
\SNIP{lemma:BrakeCaliper-allInstances-generic-oclIsTypeOfBrakeCaliper-1}{%
\ \ \isakeywordTWO{fixes}\isanewline}%
\SNIP{lemma:BrakeCaliper-allInstances-generic-oclIsTypeOfBrakeCaliper-2}{%
\ \ \ \ {\isasymtau}\ {\isacharcolon}{\kern0pt}{\isacharcolon}{\kern0pt}\ {\isachardoublequoteopen}{\isasymAA}\ st{\isachardoublequoteclose}\ \isakeywordTWO{and}\isanewline}%
\SNIP{lemma:BrakeCaliper-allInstances-generic-oclIsTypeOfBrakeCaliper-3}{%
\ \ \ \ pre{\isacharunderscore}{\kern0pt}post\ {\isacharcolon}{\kern0pt}{\isacharcolon}{\kern0pt}\ {\isachardoublequoteopen}{\isacharparenleft}{\kern0pt}{\isasymAA}{\isacharcomma}{\kern0pt}\ {\isasymAA}\ state{\isacharparenright}{\kern0pt}\ val{\isachardoublequoteclose}\isanewline}%
\SNIP{lemma:BrakeCaliper-allInstances-generic-oclIsTypeOfBrakeCaliper-4}{%
\ \ \isakeywordTWO{shows}\ {\isachardoublequoteopen}{\isasymtau}\ {\isasymTurnstile}\isanewline}%
\SNIP{lemma:BrakeCaliper-allInstances-generic-oclIsTypeOfBrakeCaliper-5}{%
\ \ \ \ {\isacharparenleft}{\kern0pt}{\isacharparenleft}{\kern0pt}OclAllInstances{\isacharunderscore}{\kern0pt}generic\ pre{\isacharunderscore}{\kern0pt}post\ BrakeCaliper{\isacharparenright}{\kern0pt}{\isacharminus}{\kern0pt}{\isachargreater}{\kern0pt}forAll\isactrlsub S\isactrlsub e\isactrlsub t{\isacharparenleft}{\kern0pt}X\ {\isacharbar}{\kern0pt}\ X\ {\isachardot}{\kern0pt}oclIsTypeOf{\isacharparenleft}{\kern0pt}BrakeCaliper{\isacharparenright}{\kern0pt}{\isacharparenright}{\kern0pt}{\isacharparenright}{\kern0pt}{\isachardoublequoteclose}\isadelimproof
\endisadelimproof
\isanewline}%
\SNIP{lemma:BrakeCaliper-allInstances-generic-oclIsTypeOfBrakeCaliper-6}{%
\isadelimproof
\ \ \endisadelimproof
\isatagproof
\isakeywordONE{unfolding}\isamarkupfalse%
\ OclAllInstances{\isacharunderscore}{\kern0pt}generic{\isacharunderscore}{\kern0pt}defined{\isacharbrackleft}{\kern0pt}simplified\ OclValid{\isacharunderscore}{\kern0pt}def{\isacharbrackright}{\kern0pt}\ UML{\isacharunderscore}{\kern0pt}Set{\isachardot}{\kern0pt}OclForall{\isacharunderscore}{\kern0pt}def%
\endisatagproof
\isanewline}%
\SNIP{lemma:BrakeCaliper-allInstances-generic-oclIsTypeOfBrakeCaliper-7}{%
\isatagproof
\ \ \isakeywordONE{unfolding}\isamarkupfalse%
\ OclAllInstances{\isacharunderscore}{\kern0pt}generic{\isacharunderscore}{\kern0pt}def\ OclValid{\isacharunderscore}{\kern0pt}def\ OclIsTypeOf\isactrlsub B\isactrlsub r\isactrlsub a\isactrlsub k\isactrlsub e\isactrlsub C\isactrlsub a\isactrlsub l\isactrlsub i\isactrlsub p\isactrlsub e\isactrlsub r{\isacharunderscore}{\kern0pt}BrakeCaliper%
\endisatagproof
\isanewline}%
\SNIP{lemma:BrakeCaliper-allInstances-generic-oclIsTypeOfBrakeCaliper-8}{%
\isatagproof
\ \ \isakeywordONE{apply}\isamarkupfalse%
{\isacharparenleft}{\kern0pt}subst\ {\isacharparenleft}{\kern0pt}{\isadigit{1}}\ {\isadigit{2}}\ {\isadigit{3}}{\isacharparenright}{\kern0pt}\ Abs{\isacharunderscore}{\kern0pt}Set\isactrlsub b\isactrlsub a\isactrlsub s\isactrlsub e{\isacharunderscore}{\kern0pt}inverse{\isacharparenright}{\kern0pt}%
\endisatagproof
\isanewline}%
\SNIP{lemma:BrakeCaliper-allInstances-generic-oclIsTypeOfBrakeCaliper-9}{%
\isatagproof
\ \ \isakeywordONE{by}\isamarkupfalse%
\ {\isacharparenleft}{\kern0pt}simp\ add{\isacharcolon}{\kern0pt}\ bot{\isacharunderscore}{\kern0pt}option{\isacharunderscore}{\kern0pt}def{\isacharcomma}{\kern0pt}\ simp{\isacharparenright}{\kern0pt}\endisatagproof
\isadelimproof
\endisadelimproof
}%
\SNIP{lemma:BrakeHose-allInstances-generic-oclIsTypeOfBrakeHose-0}{%
\setisabellecontext{Brake{\isacharunderscore}{\kern0pt}System}%
\isakeywordONE{lemma}\isamarkupfalse%
\ BrakeHose{\isacharunderscore}{\kern0pt}allInstances{\isacharunderscore}{\kern0pt}generic{\isacharunderscore}{\kern0pt}oclIsTypeOf\isactrlsub B\isactrlsub r\isactrlsub a\isactrlsub k\isactrlsub e\isactrlsub H\isactrlsub o\isactrlsub s\isactrlsub e{\isacharcolon}{\kern0pt}\isanewline}%
\SNIP{lemma:BrakeHose-allInstances-generic-oclIsTypeOfBrakeHose-1}{%
\ \ \isakeywordTWO{fixes}\isanewline}%
\SNIP{lemma:BrakeHose-allInstances-generic-oclIsTypeOfBrakeHose-2}{%
\ \ \ \ {\isasymtau}\ {\isacharcolon}{\kern0pt}{\isacharcolon}{\kern0pt}\ {\isachardoublequoteopen}{\isasymAA}\ st{\isachardoublequoteclose}\ \isakeywordTWO{and}\isanewline}%
\SNIP{lemma:BrakeHose-allInstances-generic-oclIsTypeOfBrakeHose-3}{%
\ \ \ \ pre{\isacharunderscore}{\kern0pt}post\ {\isacharcolon}{\kern0pt}{\isacharcolon}{\kern0pt}\ {\isachardoublequoteopen}{\isacharparenleft}{\kern0pt}{\isasymAA}{\isacharcomma}{\kern0pt}\ {\isasymAA}\ state{\isacharparenright}{\kern0pt}\ val{\isachardoublequoteclose}\isanewline}%
\SNIP{lemma:BrakeHose-allInstances-generic-oclIsTypeOfBrakeHose-4}{%
\ \ \isakeywordTWO{shows}\ {\isachardoublequoteopen}{\isasymtau}\ {\isasymTurnstile}\isanewline}%
\SNIP{lemma:BrakeHose-allInstances-generic-oclIsTypeOfBrakeHose-5}{%
\ \ \ \ {\isacharparenleft}{\kern0pt}{\isacharparenleft}{\kern0pt}OclAllInstances{\isacharunderscore}{\kern0pt}generic\ pre{\isacharunderscore}{\kern0pt}post\ BrakeHose{\isacharparenright}{\kern0pt}{\isacharminus}{\kern0pt}{\isachargreater}{\kern0pt}forAll\isactrlsub S\isactrlsub e\isactrlsub t{\isacharparenleft}{\kern0pt}X\ {\isacharbar}{\kern0pt}\ X\ {\isachardot}{\kern0pt}oclIsTypeOf{\isacharparenleft}{\kern0pt}BrakeHose{\isacharparenright}{\kern0pt}{\isacharparenright}{\kern0pt}{\isacharparenright}{\kern0pt}{\isachardoublequoteclose}\isadelimproof
\endisadelimproof
\isanewline}%
\SNIP{lemma:BrakeHose-allInstances-generic-oclIsTypeOfBrakeHose-6}{%
\isadelimproof
\ \ \endisadelimproof
\isatagproof
\isakeywordONE{unfolding}\isamarkupfalse%
\ OclAllInstances{\isacharunderscore}{\kern0pt}generic{\isacharunderscore}{\kern0pt}defined{\isacharbrackleft}{\kern0pt}simplified\ OclValid{\isacharunderscore}{\kern0pt}def{\isacharbrackright}{\kern0pt}\ UML{\isacharunderscore}{\kern0pt}Set{\isachardot}{\kern0pt}OclForall{\isacharunderscore}{\kern0pt}def%
\endisatagproof
\isanewline}%
\SNIP{lemma:BrakeHose-allInstances-generic-oclIsTypeOfBrakeHose-7}{%
\isatagproof
\ \ \isakeywordONE{unfolding}\isamarkupfalse%
\ OclAllInstances{\isacharunderscore}{\kern0pt}generic{\isacharunderscore}{\kern0pt}def\ OclValid{\isacharunderscore}{\kern0pt}def\ OclIsTypeOf\isactrlsub B\isactrlsub r\isactrlsub a\isactrlsub k\isactrlsub e\isactrlsub H\isactrlsub o\isactrlsub s\isactrlsub e{\isacharunderscore}{\kern0pt}BrakeHose%
\endisatagproof
\isanewline}%
\SNIP{lemma:BrakeHose-allInstances-generic-oclIsTypeOfBrakeHose-8}{%
\isatagproof
\ \ \isakeywordONE{apply}\isamarkupfalse%
{\isacharparenleft}{\kern0pt}subst\ {\isacharparenleft}{\kern0pt}{\isadigit{1}}\ {\isadigit{2}}\ {\isadigit{3}}{\isacharparenright}{\kern0pt}\ Abs{\isacharunderscore}{\kern0pt}Set\isactrlsub b\isactrlsub a\isactrlsub s\isactrlsub e{\isacharunderscore}{\kern0pt}inverse{\isacharparenright}{\kern0pt}%
\endisatagproof
\isanewline}%
\SNIP{lemma:BrakeHose-allInstances-generic-oclIsTypeOfBrakeHose-9}{%
\isatagproof
\ \ \isakeywordONE{by}\isamarkupfalse%
\ {\isacharparenleft}{\kern0pt}simp\ add{\isacharcolon}{\kern0pt}\ bot{\isacharunderscore}{\kern0pt}option{\isacharunderscore}{\kern0pt}def{\isacharcomma}{\kern0pt}\ simp{\isacharparenright}{\kern0pt}\endisatagproof
\isadelimproof
\endisadelimproof
}%
\SNIP{lemma:BrakeDisk-allInstances-generic-oclIsTypeOfBrakeDisk-0}{%
\setisabellecontext{Brake{\isacharunderscore}{\kern0pt}System}%
\isakeywordONE{lemma}\isamarkupfalse%
\ BrakeDisk{\isacharunderscore}{\kern0pt}allInstances{\isacharunderscore}{\kern0pt}generic{\isacharunderscore}{\kern0pt}oclIsTypeOf\isactrlsub B\isactrlsub r\isactrlsub a\isactrlsub k\isactrlsub e\isactrlsub D\isactrlsub i\isactrlsub s\isactrlsub k{\isacharcolon}{\kern0pt}\isanewline}%
\SNIP{lemma:BrakeDisk-allInstances-generic-oclIsTypeOfBrakeDisk-1}{%
\ \ \isakeywordTWO{fixes}\isanewline}%
\SNIP{lemma:BrakeDisk-allInstances-generic-oclIsTypeOfBrakeDisk-2}{%
\ \ \ \ {\isasymtau}\ {\isacharcolon}{\kern0pt}{\isacharcolon}{\kern0pt}\ {\isachardoublequoteopen}{\isasymAA}\ st{\isachardoublequoteclose}\ \isakeywordTWO{and}\isanewline}%
\SNIP{lemma:BrakeDisk-allInstances-generic-oclIsTypeOfBrakeDisk-3}{%
\ \ \ \ pre{\isacharunderscore}{\kern0pt}post\ {\isacharcolon}{\kern0pt}{\isacharcolon}{\kern0pt}\ {\isachardoublequoteopen}{\isacharparenleft}{\kern0pt}{\isasymAA}{\isacharcomma}{\kern0pt}\ {\isasymAA}\ state{\isacharparenright}{\kern0pt}\ val{\isachardoublequoteclose}\isanewline}%
\SNIP{lemma:BrakeDisk-allInstances-generic-oclIsTypeOfBrakeDisk-4}{%
\ \ \isakeywordTWO{shows}\ {\isachardoublequoteopen}{\isasymtau}\ {\isasymTurnstile}\isanewline}%
\SNIP{lemma:BrakeDisk-allInstances-generic-oclIsTypeOfBrakeDisk-5}{%
\ \ \ \ {\isacharparenleft}{\kern0pt}{\isacharparenleft}{\kern0pt}OclAllInstances{\isacharunderscore}{\kern0pt}generic\ pre{\isacharunderscore}{\kern0pt}post\ BrakeDisk{\isacharparenright}{\kern0pt}{\isacharminus}{\kern0pt}{\isachargreater}{\kern0pt}forAll\isactrlsub S\isactrlsub e\isactrlsub t{\isacharparenleft}{\kern0pt}X\ {\isacharbar}{\kern0pt}\ X\ {\isachardot}{\kern0pt}oclIsTypeOf{\isacharparenleft}{\kern0pt}BrakeDisk{\isacharparenright}{\kern0pt}{\isacharparenright}{\kern0pt}{\isacharparenright}{\kern0pt}{\isachardoublequoteclose}\isadelimproof
\endisadelimproof
\isanewline}%
\SNIP{lemma:BrakeDisk-allInstances-generic-oclIsTypeOfBrakeDisk-6}{%
\isadelimproof
\ \ \endisadelimproof
\isatagproof
\isakeywordONE{unfolding}\isamarkupfalse%
\ OclAllInstances{\isacharunderscore}{\kern0pt}generic{\isacharunderscore}{\kern0pt}defined{\isacharbrackleft}{\kern0pt}simplified\ OclValid{\isacharunderscore}{\kern0pt}def{\isacharbrackright}{\kern0pt}\ UML{\isacharunderscore}{\kern0pt}Set{\isachardot}{\kern0pt}OclForall{\isacharunderscore}{\kern0pt}def%
\endisatagproof
\isanewline}%
\SNIP{lemma:BrakeDisk-allInstances-generic-oclIsTypeOfBrakeDisk-7}{%
\isatagproof
\ \ \isakeywordONE{unfolding}\isamarkupfalse%
\ OclAllInstances{\isacharunderscore}{\kern0pt}generic{\isacharunderscore}{\kern0pt}def\ OclValid{\isacharunderscore}{\kern0pt}def\ OclIsTypeOf\isactrlsub B\isactrlsub r\isactrlsub a\isactrlsub k\isactrlsub e\isactrlsub D\isactrlsub i\isactrlsub s\isactrlsub k{\isacharunderscore}{\kern0pt}BrakeDisk%
\endisatagproof
\isanewline}%
\SNIP{lemma:BrakeDisk-allInstances-generic-oclIsTypeOfBrakeDisk-8}{%
\isatagproof
\ \ \isakeywordONE{apply}\isamarkupfalse%
{\isacharparenleft}{\kern0pt}subst\ {\isacharparenleft}{\kern0pt}{\isadigit{1}}\ {\isadigit{2}}\ {\isadigit{3}}{\isacharparenright}{\kern0pt}\ Abs{\isacharunderscore}{\kern0pt}Set\isactrlsub b\isactrlsub a\isactrlsub s\isactrlsub e{\isacharunderscore}{\kern0pt}inverse{\isacharparenright}{\kern0pt}%
\endisatagproof
\isanewline}%
\SNIP{lemma:BrakeDisk-allInstances-generic-oclIsTypeOfBrakeDisk-9}{%
\isatagproof
\ \ \isakeywordONE{by}\isamarkupfalse%
\ {\isacharparenleft}{\kern0pt}simp\ add{\isacharcolon}{\kern0pt}\ bot{\isacharunderscore}{\kern0pt}option{\isacharunderscore}{\kern0pt}def{\isacharcomma}{\kern0pt}\ simp{\isacharparenright}{\kern0pt}\endisatagproof
\isadelimproof
\endisadelimproof
}%
\SNIP{lemma:BrakePad-allInstances-generic-oclIsTypeOfBrakePad-0}{%
\setisabellecontext{Brake{\isacharunderscore}{\kern0pt}System}%
\isakeywordONE{lemma}\isamarkupfalse%
\ BrakePad{\isacharunderscore}{\kern0pt}allInstances{\isacharunderscore}{\kern0pt}generic{\isacharunderscore}{\kern0pt}oclIsTypeOf\isactrlsub B\isactrlsub r\isactrlsub a\isactrlsub k\isactrlsub e\isactrlsub P\isactrlsub a\isactrlsub d{\isacharcolon}{\kern0pt}\isanewline}%
\SNIP{lemma:BrakePad-allInstances-generic-oclIsTypeOfBrakePad-1}{%
\ \ \isakeywordTWO{fixes}\isanewline}%
\SNIP{lemma:BrakePad-allInstances-generic-oclIsTypeOfBrakePad-2}{%
\ \ \ \ {\isasymtau}\ {\isacharcolon}{\kern0pt}{\isacharcolon}{\kern0pt}\ {\isachardoublequoteopen}{\isasymAA}\ st{\isachardoublequoteclose}\ \isakeywordTWO{and}\isanewline}%
\SNIP{lemma:BrakePad-allInstances-generic-oclIsTypeOfBrakePad-3}{%
\ \ \ \ pre{\isacharunderscore}{\kern0pt}post\ {\isacharcolon}{\kern0pt}{\isacharcolon}{\kern0pt}\ {\isachardoublequoteopen}{\isacharparenleft}{\kern0pt}{\isasymAA}{\isacharcomma}{\kern0pt}\ {\isasymAA}\ state{\isacharparenright}{\kern0pt}\ val{\isachardoublequoteclose}\isanewline}%
\SNIP{lemma:BrakePad-allInstances-generic-oclIsTypeOfBrakePad-4}{%
\ \ \isakeywordTWO{shows}\ {\isachardoublequoteopen}{\isasymtau}\ {\isasymTurnstile}\isanewline}%
\SNIP{lemma:BrakePad-allInstances-generic-oclIsTypeOfBrakePad-5}{%
\ \ \ \ {\isacharparenleft}{\kern0pt}{\isacharparenleft}{\kern0pt}OclAllInstances{\isacharunderscore}{\kern0pt}generic\ pre{\isacharunderscore}{\kern0pt}post\ BrakePad{\isacharparenright}{\kern0pt}{\isacharminus}{\kern0pt}{\isachargreater}{\kern0pt}forAll\isactrlsub S\isactrlsub e\isactrlsub t{\isacharparenleft}{\kern0pt}X\ {\isacharbar}{\kern0pt}\ X\ {\isachardot}{\kern0pt}oclIsTypeOf{\isacharparenleft}{\kern0pt}BrakePad{\isacharparenright}{\kern0pt}{\isacharparenright}{\kern0pt}{\isacharparenright}{\kern0pt}{\isachardoublequoteclose}\isadelimproof
\endisadelimproof
\isanewline}%
\SNIP{lemma:BrakePad-allInstances-generic-oclIsTypeOfBrakePad-6}{%
\isadelimproof
\ \ \endisadelimproof
\isatagproof
\isakeywordONE{unfolding}\isamarkupfalse%
\ OclAllInstances{\isacharunderscore}{\kern0pt}generic{\isacharunderscore}{\kern0pt}defined{\isacharbrackleft}{\kern0pt}simplified\ OclValid{\isacharunderscore}{\kern0pt}def{\isacharbrackright}{\kern0pt}\ UML{\isacharunderscore}{\kern0pt}Set{\isachardot}{\kern0pt}OclForall{\isacharunderscore}{\kern0pt}def%
\endisatagproof
\isanewline}%
\SNIP{lemma:BrakePad-allInstances-generic-oclIsTypeOfBrakePad-7}{%
\isatagproof
\ \ \isakeywordONE{unfolding}\isamarkupfalse%
\ OclAllInstances{\isacharunderscore}{\kern0pt}generic{\isacharunderscore}{\kern0pt}def\ OclValid{\isacharunderscore}{\kern0pt}def\ OclIsTypeOf\isactrlsub B\isactrlsub r\isactrlsub a\isactrlsub k\isactrlsub e\isactrlsub P\isactrlsub a\isactrlsub d{\isacharunderscore}{\kern0pt}BrakePad%
\endisatagproof
\isanewline}%
\SNIP{lemma:BrakePad-allInstances-generic-oclIsTypeOfBrakePad-8}{%
\isatagproof
\ \ \isakeywordONE{apply}\isamarkupfalse%
{\isacharparenleft}{\kern0pt}subst\ {\isacharparenleft}{\kern0pt}{\isadigit{1}}\ {\isadigit{2}}\ {\isadigit{3}}{\isacharparenright}{\kern0pt}\ Abs{\isacharunderscore}{\kern0pt}Set\isactrlsub b\isactrlsub a\isactrlsub s\isactrlsub e{\isacharunderscore}{\kern0pt}inverse{\isacharparenright}{\kern0pt}%
\endisatagproof
\isanewline}%
\SNIP{lemma:BrakePad-allInstances-generic-oclIsTypeOfBrakePad-9}{%
\isatagproof
\ \ \isakeywordONE{by}\isamarkupfalse%
\ {\isacharparenleft}{\kern0pt}simp\ add{\isacharcolon}{\kern0pt}\ bot{\isacharunderscore}{\kern0pt}option{\isacharunderscore}{\kern0pt}def{\isacharcomma}{\kern0pt}\ simp{\isacharparenright}{\kern0pt}\endisatagproof
\isadelimproof
\endisadelimproof
}%
\SNIP{lemma:CAD-Model-allInstances-generic-oclIsTypeOfCAD-Model-0}{%
\setisabellecontext{Brake{\isacharunderscore}{\kern0pt}System}%
\isakeywordONE{lemma}\isamarkupfalse%
\ CAD{\isacharunderscore}{\kern0pt}Model{\isacharunderscore}{\kern0pt}allInstances{\isacharunderscore}{\kern0pt}generic{\isacharunderscore}{\kern0pt}oclIsTypeOf\isactrlsub C\isactrlsub A\isactrlsub D\isactrlsub {\isacharunderscore}{\kern0pt}\isactrlsub M\isactrlsub o\isactrlsub d\isactrlsub e\isactrlsub l{\isacharcolon}{\kern0pt}\isanewline}%
\SNIP{lemma:CAD-Model-allInstances-generic-oclIsTypeOfCAD-Model-1}{%
\ \ \isakeywordTWO{fixes}\isanewline}%
\SNIP{lemma:CAD-Model-allInstances-generic-oclIsTypeOfCAD-Model-2}{%
\ \ \ \ {\isasymtau}\ {\isacharcolon}{\kern0pt}{\isacharcolon}{\kern0pt}\ {\isachardoublequoteopen}{\isasymAA}\ st{\isachardoublequoteclose}\ \isakeywordTWO{and}\isanewline}%
\SNIP{lemma:CAD-Model-allInstances-generic-oclIsTypeOfCAD-Model-3}{%
\ \ \ \ pre{\isacharunderscore}{\kern0pt}post\ {\isacharcolon}{\kern0pt}{\isacharcolon}{\kern0pt}\ {\isachardoublequoteopen}{\isacharparenleft}{\kern0pt}{\isasymAA}{\isacharcomma}{\kern0pt}\ {\isasymAA}\ state{\isacharparenright}{\kern0pt}\ val{\isachardoublequoteclose}\isanewline}%
\SNIP{lemma:CAD-Model-allInstances-generic-oclIsTypeOfCAD-Model-4}{%
\ \ \isakeywordTWO{shows}\ {\isachardoublequoteopen}{\isasymtau}\ {\isasymTurnstile}\isanewline}%
\SNIP{lemma:CAD-Model-allInstances-generic-oclIsTypeOfCAD-Model-5}{%
\ \ \ \ {\isacharparenleft}{\kern0pt}{\isacharparenleft}{\kern0pt}OclAllInstances{\isacharunderscore}{\kern0pt}generic\ pre{\isacharunderscore}{\kern0pt}post\ CAD{\isacharunderscore}{\kern0pt}Model{\isacharparenright}{\kern0pt}{\isacharminus}{\kern0pt}{\isachargreater}{\kern0pt}forAll\isactrlsub S\isactrlsub e\isactrlsub t{\isacharparenleft}{\kern0pt}X\ {\isacharbar}{\kern0pt}\ X\ {\isachardot}{\kern0pt}oclIsTypeOf{\isacharparenleft}{\kern0pt}CAD{\isacharunderscore}{\kern0pt}Model{\isacharparenright}{\kern0pt}{\isacharparenright}{\kern0pt}{\isacharparenright}{\kern0pt}{\isachardoublequoteclose}\isadelimproof
\endisadelimproof
\isanewline}%
\SNIP{lemma:CAD-Model-allInstances-generic-oclIsTypeOfCAD-Model-6}{%
\isadelimproof
\ \ \endisadelimproof
\isatagproof
\isakeywordONE{unfolding}\isamarkupfalse%
\ OclAllInstances{\isacharunderscore}{\kern0pt}generic{\isacharunderscore}{\kern0pt}defined{\isacharbrackleft}{\kern0pt}simplified\ OclValid{\isacharunderscore}{\kern0pt}def{\isacharbrackright}{\kern0pt}\ UML{\isacharunderscore}{\kern0pt}Set{\isachardot}{\kern0pt}OclForall{\isacharunderscore}{\kern0pt}def%
\endisatagproof
\isanewline}%
\SNIP{lemma:CAD-Model-allInstances-generic-oclIsTypeOfCAD-Model-7}{%
\isatagproof
\ \ \isakeywordONE{unfolding}\isamarkupfalse%
\ OclAllInstances{\isacharunderscore}{\kern0pt}generic{\isacharunderscore}{\kern0pt}def\ OclValid{\isacharunderscore}{\kern0pt}def\ OclIsTypeOf\isactrlsub C\isactrlsub A\isactrlsub D\isactrlsub {\isacharunderscore}{\kern0pt}\isactrlsub M\isactrlsub o\isactrlsub d\isactrlsub e\isactrlsub l{\isacharunderscore}{\kern0pt}CAD{\isacharunderscore}{\kern0pt}Model%
\endisatagproof
\isanewline}%
\SNIP{lemma:CAD-Model-allInstances-generic-oclIsTypeOfCAD-Model-8}{%
\isatagproof
\ \ \isakeywordONE{apply}\isamarkupfalse%
{\isacharparenleft}{\kern0pt}subst\ {\isacharparenleft}{\kern0pt}{\isadigit{1}}\ {\isadigit{2}}\ {\isadigit{3}}{\isacharparenright}{\kern0pt}\ Abs{\isacharunderscore}{\kern0pt}Set\isactrlsub b\isactrlsub a\isactrlsub s\isactrlsub e{\isacharunderscore}{\kern0pt}inverse{\isacharparenright}{\kern0pt}%
\endisatagproof
\isanewline}%
\SNIP{lemma:CAD-Model-allInstances-generic-oclIsTypeOfCAD-Model-9}{%
\isatagproof
\ \ \isakeywordONE{by}\isamarkupfalse%
\ {\isacharparenleft}{\kern0pt}simp\ add{\isacharcolon}{\kern0pt}\ bot{\isacharunderscore}{\kern0pt}option{\isacharunderscore}{\kern0pt}def{\isacharcomma}{\kern0pt}\ simp{\isacharparenright}{\kern0pt}\endisatagproof
\isadelimproof
\endisadelimproof
}%
\SNIP{lemma:Namespace-allInstances-generic-oclIsTypeOfNamespace-0}{%
\setisabellecontext{Brake{\isacharunderscore}{\kern0pt}System}%
\isakeywordONE{lemma}\isamarkupfalse%
\ Namespace{\isacharunderscore}{\kern0pt}allInstances{\isacharunderscore}{\kern0pt}generic{\isacharunderscore}{\kern0pt}oclIsTypeOf\isactrlsub N\isactrlsub a\isactrlsub m\isactrlsub e\isactrlsub s\isactrlsub p\isactrlsub a\isactrlsub c\isactrlsub e{\isacharcolon}{\kern0pt}\isanewline}%
\SNIP{lemma:Namespace-allInstances-generic-oclIsTypeOfNamespace-1}{%
\ \ \isakeywordTWO{fixes}\isanewline}%
\SNIP{lemma:Namespace-allInstances-generic-oclIsTypeOfNamespace-2}{%
\ \ \ \ {\isasymtau}\ {\isacharcolon}{\kern0pt}{\isacharcolon}{\kern0pt}\ {\isachardoublequoteopen}{\isasymAA}\ st{\isachardoublequoteclose}\ \isakeywordTWO{and}\isanewline}%
\SNIP{lemma:Namespace-allInstances-generic-oclIsTypeOfNamespace-3}{%
\ \ \ \ pre{\isacharunderscore}{\kern0pt}post\ {\isacharcolon}{\kern0pt}{\isacharcolon}{\kern0pt}\ {\isachardoublequoteopen}{\isacharparenleft}{\kern0pt}{\isasymAA}{\isacharcomma}{\kern0pt}\ {\isasymAA}\ state{\isacharparenright}{\kern0pt}\ val{\isachardoublequoteclose}\isanewline}%
\SNIP{lemma:Namespace-allInstances-generic-oclIsTypeOfNamespace-4}{%
\ \ \isakeywordTWO{shows}\ {\isachardoublequoteopen}{\isasymtau}\ {\isasymTurnstile}\isanewline}%
\SNIP{lemma:Namespace-allInstances-generic-oclIsTypeOfNamespace-5}{%
\ \ \ \ {\isacharparenleft}{\kern0pt}{\isacharparenleft}{\kern0pt}OclAllInstances{\isacharunderscore}{\kern0pt}generic\ pre{\isacharunderscore}{\kern0pt}post\ Namespace{\isacharparenright}{\kern0pt}{\isacharminus}{\kern0pt}{\isachargreater}{\kern0pt}forAll\isactrlsub S\isactrlsub e\isactrlsub t{\isacharparenleft}{\kern0pt}X\ {\isacharbar}{\kern0pt}\ X\ {\isachardot}{\kern0pt}oclIsTypeOf{\isacharparenleft}{\kern0pt}Namespace{\isacharparenright}{\kern0pt}{\isacharparenright}{\kern0pt}{\isacharparenright}{\kern0pt}{\isachardoublequoteclose}\isadelimproof
\endisadelimproof
\isanewline}%
\SNIP{lemma:Namespace-allInstances-generic-oclIsTypeOfNamespace-6}{%
\isadelimproof
\ \ \endisadelimproof
\isatagproof
\isakeywordONE{unfolding}\isamarkupfalse%
\ OclAllInstances{\isacharunderscore}{\kern0pt}generic{\isacharunderscore}{\kern0pt}defined{\isacharbrackleft}{\kern0pt}simplified\ OclValid{\isacharunderscore}{\kern0pt}def{\isacharbrackright}{\kern0pt}\ UML{\isacharunderscore}{\kern0pt}Set{\isachardot}{\kern0pt}OclForall{\isacharunderscore}{\kern0pt}def%
\endisatagproof
\isanewline}%
\SNIP{lemma:Namespace-allInstances-generic-oclIsTypeOfNamespace-7}{%
\isatagproof
\ \ \isakeywordONE{unfolding}\isamarkupfalse%
\ OclAllInstances{\isacharunderscore}{\kern0pt}generic{\isacharunderscore}{\kern0pt}def\ OclValid{\isacharunderscore}{\kern0pt}def\ OclIsTypeOf\isactrlsub N\isactrlsub a\isactrlsub m\isactrlsub e\isactrlsub s\isactrlsub p\isactrlsub a\isactrlsub c\isactrlsub e{\isacharunderscore}{\kern0pt}Namespace%
\endisatagproof
\isanewline}%
\SNIP{lemma:Namespace-allInstances-generic-oclIsTypeOfNamespace-8}{%
\isatagproof
\ \ \isakeywordONE{apply}\isamarkupfalse%
{\isacharparenleft}{\kern0pt}subst\ {\isacharparenleft}{\kern0pt}{\isadigit{1}}\ {\isadigit{2}}\ {\isadigit{3}}{\isacharparenright}{\kern0pt}\ Abs{\isacharunderscore}{\kern0pt}Set\isactrlsub b\isactrlsub a\isactrlsub s\isactrlsub e{\isacharunderscore}{\kern0pt}inverse{\isacharparenright}{\kern0pt}%
\endisatagproof
\isanewline}%
\SNIP{lemma:Namespace-allInstances-generic-oclIsTypeOfNamespace-9}{%
\isatagproof
\ \ \isakeywordONE{by}\isamarkupfalse%
\ {\isacharparenleft}{\kern0pt}simp\ add{\isacharcolon}{\kern0pt}\ bot{\isacharunderscore}{\kern0pt}option{\isacharunderscore}{\kern0pt}def{\isacharcomma}{\kern0pt}\ simp{\isacharparenright}{\kern0pt}\endisatagproof
\isadelimproof
\endisadelimproof
}%
\SNIP{lemma:Parameter-allInstances-generic-oclIsTypeOfParameter-0}{%
\setisabellecontext{Brake{\isacharunderscore}{\kern0pt}System}%
\isakeywordONE{lemma}\isamarkupfalse%
\ Parameter{\isacharunderscore}{\kern0pt}allInstances{\isacharunderscore}{\kern0pt}generic{\isacharunderscore}{\kern0pt}oclIsTypeOf\isactrlsub P\isactrlsub a\isactrlsub r\isactrlsub a\isactrlsub m\isactrlsub e\isactrlsub t\isactrlsub e\isactrlsub r{\isacharcolon}{\kern0pt}\isanewline}%
\SNIP{lemma:Parameter-allInstances-generic-oclIsTypeOfParameter-1}{%
\ \ \isakeywordTWO{fixes}\isanewline}%
\SNIP{lemma:Parameter-allInstances-generic-oclIsTypeOfParameter-2}{%
\ \ \ \ {\isasymtau}\ {\isacharcolon}{\kern0pt}{\isacharcolon}{\kern0pt}\ {\isachardoublequoteopen}{\isasymAA}\ st{\isachardoublequoteclose}\ \isakeywordTWO{and}\isanewline}%
\SNIP{lemma:Parameter-allInstances-generic-oclIsTypeOfParameter-3}{%
\ \ \ \ pre{\isacharunderscore}{\kern0pt}post\ {\isacharcolon}{\kern0pt}{\isacharcolon}{\kern0pt}\ {\isachardoublequoteopen}{\isacharparenleft}{\kern0pt}{\isasymAA}{\isacharcomma}{\kern0pt}\ {\isasymAA}\ state{\isacharparenright}{\kern0pt}\ val{\isachardoublequoteclose}\isanewline}%
\SNIP{lemma:Parameter-allInstances-generic-oclIsTypeOfParameter-4}{%
\ \ \isakeywordTWO{shows}\ {\isachardoublequoteopen}{\isasymtau}\ {\isasymTurnstile}\isanewline}%
\SNIP{lemma:Parameter-allInstances-generic-oclIsTypeOfParameter-5}{%
\ \ \ \ {\isacharparenleft}{\kern0pt}{\isacharparenleft}{\kern0pt}OclAllInstances{\isacharunderscore}{\kern0pt}generic\ pre{\isacharunderscore}{\kern0pt}post\ Parameter{\isacharparenright}{\kern0pt}{\isacharminus}{\kern0pt}{\isachargreater}{\kern0pt}forAll\isactrlsub S\isactrlsub e\isactrlsub t{\isacharparenleft}{\kern0pt}X\ {\isacharbar}{\kern0pt}\ X\ {\isachardot}{\kern0pt}oclIsTypeOf{\isacharparenleft}{\kern0pt}Parameter{\isacharparenright}{\kern0pt}{\isacharparenright}{\kern0pt}{\isacharparenright}{\kern0pt}{\isachardoublequoteclose}\isadelimproof
\endisadelimproof
\isanewline}%
\SNIP{lemma:Parameter-allInstances-generic-oclIsTypeOfParameter-6}{%
\isadelimproof
\ \ \endisadelimproof
\isatagproof
\isakeywordONE{unfolding}\isamarkupfalse%
\ OclAllInstances{\isacharunderscore}{\kern0pt}generic{\isacharunderscore}{\kern0pt}defined{\isacharbrackleft}{\kern0pt}simplified\ OclValid{\isacharunderscore}{\kern0pt}def{\isacharbrackright}{\kern0pt}\ UML{\isacharunderscore}{\kern0pt}Set{\isachardot}{\kern0pt}OclForall{\isacharunderscore}{\kern0pt}def%
\endisatagproof
\isanewline}%
\SNIP{lemma:Parameter-allInstances-generic-oclIsTypeOfParameter-7}{%
\isatagproof
\ \ \isakeywordONE{unfolding}\isamarkupfalse%
\ OclAllInstances{\isacharunderscore}{\kern0pt}generic{\isacharunderscore}{\kern0pt}def\ OclValid{\isacharunderscore}{\kern0pt}def\ OclIsTypeOf\isactrlsub P\isactrlsub a\isactrlsub r\isactrlsub a\isactrlsub m\isactrlsub e\isactrlsub t\isactrlsub e\isactrlsub r{\isacharunderscore}{\kern0pt}Parameter%
\endisatagproof
\isanewline}%
\SNIP{lemma:Parameter-allInstances-generic-oclIsTypeOfParameter-8}{%
\isatagproof
\ \ \isakeywordONE{apply}\isamarkupfalse%
{\isacharparenleft}{\kern0pt}subst\ {\isacharparenleft}{\kern0pt}{\isadigit{1}}\ {\isadigit{2}}\ {\isadigit{3}}{\isacharparenright}{\kern0pt}\ Abs{\isacharunderscore}{\kern0pt}Set\isactrlsub b\isactrlsub a\isactrlsub s\isactrlsub e{\isacharunderscore}{\kern0pt}inverse{\isacharparenright}{\kern0pt}%
\endisatagproof
\isanewline}%
\SNIP{lemma:Parameter-allInstances-generic-oclIsTypeOfParameter-9}{%
\isatagproof
\ \ \isakeywordONE{by}\isamarkupfalse%
\ {\isacharparenleft}{\kern0pt}simp\ add{\isacharcolon}{\kern0pt}\ bot{\isacharunderscore}{\kern0pt}option{\isacharunderscore}{\kern0pt}def{\isacharcomma}{\kern0pt}\ simp{\isacharparenright}{\kern0pt}\endisatagproof
\isadelimproof
\endisadelimproof
}%
\SNIP{lemma:NumericParameter-allInstances-generic-oclIsTypeOfNumericParameter-0}{%
\setisabellecontext{Brake{\isacharunderscore}{\kern0pt}System}%
\isakeywordONE{lemma}\isamarkupfalse%
\ NumericParameter{\isacharunderscore}{\kern0pt}allInstances{\isacharunderscore}{\kern0pt}generic{\isacharunderscore}{\kern0pt}oclIsTypeOf\isactrlsub N\isactrlsub u\isactrlsub m\isactrlsub e\isactrlsub r\isactrlsub i\isactrlsub c\isactrlsub P\isactrlsub a\isactrlsub r\isactrlsub a\isactrlsub m\isactrlsub e\isactrlsub t\isactrlsub e\isactrlsub r{\isacharcolon}{\kern0pt}\isanewline}%
\SNIP{lemma:NumericParameter-allInstances-generic-oclIsTypeOfNumericParameter-1}{%
\ \ \isakeywordTWO{fixes}\isanewline}%
\SNIP{lemma:NumericParameter-allInstances-generic-oclIsTypeOfNumericParameter-2}{%
\ \ \ \ {\isasymtau}\ {\isacharcolon}{\kern0pt}{\isacharcolon}{\kern0pt}\ {\isachardoublequoteopen}{\isasymAA}\ st{\isachardoublequoteclose}\ \isakeywordTWO{and}\isanewline}%
\SNIP{lemma:NumericParameter-allInstances-generic-oclIsTypeOfNumericParameter-3}{%
\ \ \ \ pre{\isacharunderscore}{\kern0pt}post\ {\isacharcolon}{\kern0pt}{\isacharcolon}{\kern0pt}\ {\isachardoublequoteopen}{\isacharparenleft}{\kern0pt}{\isasymAA}{\isacharcomma}{\kern0pt}\ {\isasymAA}\ state{\isacharparenright}{\kern0pt}\ val{\isachardoublequoteclose}\isanewline}%
\SNIP{lemma:NumericParameter-allInstances-generic-oclIsTypeOfNumericParameter-4}{%
\ \ \isakeywordTWO{shows}\ {\isachardoublequoteopen}{\isasymtau}\ {\isasymTurnstile}\ {\isacharparenleft}{\kern0pt}{\isacharparenleft}{\kern0pt}OclAllInstances{\isacharunderscore}{\kern0pt}generic\ pre{\isacharunderscore}{\kern0pt}post\ NumericParameter{\isacharparenright}{\kern0pt}\isanewline}%
\SNIP{lemma:NumericParameter-allInstances-generic-oclIsTypeOfNumericParameter-5}{%
\ \ \ \ \ \ \ \ \ \ \ \ \ \ \ \ \ \ {\isacharminus}{\kern0pt}{\isachargreater}{\kern0pt}forAll\isactrlsub S\isactrlsub e\isactrlsub t{\isacharparenleft}{\kern0pt}X\ {\isacharbar}{\kern0pt}\ X\ {\isachardot}{\kern0pt}oclIsTypeOf{\isacharparenleft}{\kern0pt}NumericParameter{\isacharparenright}{\kern0pt}{\isacharparenright}{\kern0pt}{\isacharparenright}{\kern0pt}{\isachardoublequoteclose}\isadelimproof
\endisadelimproof
\isanewline}%
\SNIP{lemma:NumericParameter-allInstances-generic-oclIsTypeOfNumericParameter-6}{%
\isadelimproof
\ \ \endisadelimproof
\isatagproof
\isakeywordONE{unfolding}\isamarkupfalse%
\ OclAllInstances{\isacharunderscore}{\kern0pt}generic{\isacharunderscore}{\kern0pt}defined{\isacharbrackleft}{\kern0pt}simplified\ OclValid{\isacharunderscore}{\kern0pt}def{\isacharbrackright}{\kern0pt}\ UML{\isacharunderscore}{\kern0pt}Set{\isachardot}{\kern0pt}OclForall{\isacharunderscore}{\kern0pt}def%
\endisatagproof
\isanewline}%
\SNIP{lemma:NumericParameter-allInstances-generic-oclIsTypeOfNumericParameter-7}{%
\isatagproof
\ \ \isakeywordONE{unfolding}\isamarkupfalse%
\ OclAllInstances{\isacharunderscore}{\kern0pt}generic{\isacharunderscore}{\kern0pt}def\ OclValid{\isacharunderscore}{\kern0pt}def\ OclIsTypeOf\isactrlsub N\isactrlsub u\isactrlsub m\isactrlsub e\isactrlsub r\isactrlsub i\isactrlsub c\isactrlsub P\isactrlsub a\isactrlsub r\isactrlsub a\isactrlsub m\isactrlsub e\isactrlsub t\isactrlsub e\isactrlsub r{\isacharunderscore}{\kern0pt}NumericParameter%
\endisatagproof
\isanewline}%
\SNIP{lemma:NumericParameter-allInstances-generic-oclIsTypeOfNumericParameter-8}{%
\isatagproof
\ \ \isakeywordONE{apply}\isamarkupfalse%
{\isacharparenleft}{\kern0pt}subst\ {\isacharparenleft}{\kern0pt}{\isadigit{1}}\ {\isadigit{2}}\ {\isadigit{3}}{\isacharparenright}{\kern0pt}\ Abs{\isacharunderscore}{\kern0pt}Set\isactrlsub b\isactrlsub a\isactrlsub s\isactrlsub e{\isacharunderscore}{\kern0pt}inverse{\isacharparenright}{\kern0pt}%
\endisatagproof
\isanewline}%
\SNIP{lemma:NumericParameter-allInstances-generic-oclIsTypeOfNumericParameter-9}{%
\isatagproof
\ \ \isakeywordONE{by}\isamarkupfalse%
\ {\isacharparenleft}{\kern0pt}simp\ add{\isacharcolon}{\kern0pt}\ bot{\isacharunderscore}{\kern0pt}option{\isacharunderscore}{\kern0pt}def{\isacharcomma}{\kern0pt}\ simp{\isacharparenright}{\kern0pt}\endisatagproof
\isadelimproof
\endisadelimproof
}%
\SNIP{lemma:StringParameter-allInstances-generic-oclIsTypeOfStringParameter-0}{%
\setisabellecontext{Brake{\isacharunderscore}{\kern0pt}System}%
\isakeywordONE{lemma}\isamarkupfalse%
\ StringParameter{\isacharunderscore}{\kern0pt}allInstances{\isacharunderscore}{\kern0pt}generic{\isacharunderscore}{\kern0pt}oclIsTypeOf\isactrlsub S\isactrlsub t\isactrlsub r\isactrlsub i\isactrlsub n\isactrlsub g\isactrlsub P\isactrlsub a\isactrlsub r\isactrlsub a\isactrlsub m\isactrlsub e\isactrlsub t\isactrlsub e\isactrlsub r{\isacharcolon}{\kern0pt}\isanewline}%
\SNIP{lemma:StringParameter-allInstances-generic-oclIsTypeOfStringParameter-1}{%
\ \ \isakeywordTWO{fixes}\isanewline}%
\SNIP{lemma:StringParameter-allInstances-generic-oclIsTypeOfStringParameter-2}{%
\ \ \ \ {\isasymtau}\ {\isacharcolon}{\kern0pt}{\isacharcolon}{\kern0pt}\ {\isachardoublequoteopen}{\isasymAA}\ st{\isachardoublequoteclose}\ \isakeywordTWO{and}\isanewline}%
\SNIP{lemma:StringParameter-allInstances-generic-oclIsTypeOfStringParameter-3}{%
\ \ \ \ pre{\isacharunderscore}{\kern0pt}post\ {\isacharcolon}{\kern0pt}{\isacharcolon}{\kern0pt}\ {\isachardoublequoteopen}{\isacharparenleft}{\kern0pt}{\isasymAA}{\isacharcomma}{\kern0pt}\ {\isasymAA}\ state{\isacharparenright}{\kern0pt}\ val{\isachardoublequoteclose}\isanewline}%
\SNIP{lemma:StringParameter-allInstances-generic-oclIsTypeOfStringParameter-4}{%
\ \ \isakeywordTWO{shows}\ {\isachardoublequoteopen}{\isasymtau}\ {\isasymTurnstile}\ {\isacharparenleft}{\kern0pt}{\isacharparenleft}{\kern0pt}OclAllInstances{\isacharunderscore}{\kern0pt}generic\ pre{\isacharunderscore}{\kern0pt}post\ StringParameter{\isacharparenright}{\kern0pt}\isanewline}%
\SNIP{lemma:StringParameter-allInstances-generic-oclIsTypeOfStringParameter-5}{%
\ \ \ \ \ \ \ \ \ \ \ \ \ \ \ \ \ \ {\isacharminus}{\kern0pt}{\isachargreater}{\kern0pt}forAll\isactrlsub S\isactrlsub e\isactrlsub t{\isacharparenleft}{\kern0pt}X\ {\isacharbar}{\kern0pt}\ X\ {\isachardot}{\kern0pt}oclIsTypeOf{\isacharparenleft}{\kern0pt}StringParameter{\isacharparenright}{\kern0pt}{\isacharparenright}{\kern0pt}{\isacharparenright}{\kern0pt}{\isachardoublequoteclose}\isadelimproof
\endisadelimproof
\isanewline}%
\SNIP{lemma:StringParameter-allInstances-generic-oclIsTypeOfStringParameter-6}{%
\isadelimproof
\ \ \endisadelimproof
\isatagproof
\isakeywordONE{unfolding}\isamarkupfalse%
\ OclAllInstances{\isacharunderscore}{\kern0pt}generic{\isacharunderscore}{\kern0pt}defined{\isacharbrackleft}{\kern0pt}simplified\ OclValid{\isacharunderscore}{\kern0pt}def{\isacharbrackright}{\kern0pt}\ UML{\isacharunderscore}{\kern0pt}Set{\isachardot}{\kern0pt}OclForall{\isacharunderscore}{\kern0pt}def%
\endisatagproof
\isanewline}%
\SNIP{lemma:StringParameter-allInstances-generic-oclIsTypeOfStringParameter-7}{%
\isatagproof
\ \ \isakeywordONE{unfolding}\isamarkupfalse%
\ OclAllInstances{\isacharunderscore}{\kern0pt}generic{\isacharunderscore}{\kern0pt}def\ OclValid{\isacharunderscore}{\kern0pt}def\ OclIsTypeOf\isactrlsub S\isactrlsub t\isactrlsub r\isactrlsub i\isactrlsub n\isactrlsub g\isactrlsub P\isactrlsub a\isactrlsub r\isactrlsub a\isactrlsub m\isactrlsub e\isactrlsub t\isactrlsub e\isactrlsub r{\isacharunderscore}{\kern0pt}StringParameter%
\endisatagproof
\isanewline}%
\SNIP{lemma:StringParameter-allInstances-generic-oclIsTypeOfStringParameter-8}{%
\isatagproof
\ \ \isakeywordONE{apply}\isamarkupfalse%
{\isacharparenleft}{\kern0pt}subst\ {\isacharparenleft}{\kern0pt}{\isadigit{1}}\ {\isadigit{2}}\ {\isadigit{3}}{\isacharparenright}{\kern0pt}\ Abs{\isacharunderscore}{\kern0pt}Set\isactrlsub b\isactrlsub a\isactrlsub s\isactrlsub e{\isacharunderscore}{\kern0pt}inverse{\isacharparenright}{\kern0pt}%
\endisatagproof
\isanewline}%
\SNIP{lemma:StringParameter-allInstances-generic-oclIsTypeOfStringParameter-9}{%
\isatagproof
\ \ \isakeywordONE{by}\isamarkupfalse%
\ {\isacharparenleft}{\kern0pt}simp\ add{\isacharcolon}{\kern0pt}\ bot{\isacharunderscore}{\kern0pt}option{\isacharunderscore}{\kern0pt}def{\isacharcomma}{\kern0pt}\ simp{\isacharparenright}{\kern0pt}\endisatagproof
\isadelimproof
\endisadelimproof
}%
\SNIP{lemma:BooleanParameter-allInstances-generic-oclIsTypeOfBooleanParameter-0}{%
\setisabellecontext{Brake{\isacharunderscore}{\kern0pt}System}%
\isakeywordONE{lemma}\isamarkupfalse%
\ BooleanParameter{\isacharunderscore}{\kern0pt}allInstances{\isacharunderscore}{\kern0pt}generic{\isacharunderscore}{\kern0pt}oclIsTypeOf\isactrlsub B\isactrlsub o\isactrlsub o\isactrlsub l\isactrlsub e\isactrlsub a\isactrlsub n\isactrlsub P\isactrlsub a\isactrlsub r\isactrlsub a\isactrlsub m\isactrlsub e\isactrlsub t\isactrlsub e\isactrlsub r{\isacharcolon}{\kern0pt}\isanewline}%
\SNIP{lemma:BooleanParameter-allInstances-generic-oclIsTypeOfBooleanParameter-1}{%
\ \ \isakeywordTWO{fixes}\isanewline}%
\SNIP{lemma:BooleanParameter-allInstances-generic-oclIsTypeOfBooleanParameter-2}{%
\ \ \ \ {\isasymtau}\ {\isacharcolon}{\kern0pt}{\isacharcolon}{\kern0pt}\ {\isachardoublequoteopen}{\isasymAA}\ st{\isachardoublequoteclose}\ \isakeywordTWO{and}\isanewline}%
\SNIP{lemma:BooleanParameter-allInstances-generic-oclIsTypeOfBooleanParameter-3}{%
\ \ \ \ pre{\isacharunderscore}{\kern0pt}post\ {\isacharcolon}{\kern0pt}{\isacharcolon}{\kern0pt}\ {\isachardoublequoteopen}{\isacharparenleft}{\kern0pt}{\isasymAA}{\isacharcomma}{\kern0pt}\ {\isasymAA}\ state{\isacharparenright}{\kern0pt}\ val{\isachardoublequoteclose}\isanewline}%
\SNIP{lemma:BooleanParameter-allInstances-generic-oclIsTypeOfBooleanParameter-4}{%
\ \ \isakeywordTWO{shows}\ {\isachardoublequoteopen}{\isasymtau}\ {\isasymTurnstile}\ {\isacharparenleft}{\kern0pt}{\isacharparenleft}{\kern0pt}OclAllInstances{\isacharunderscore}{\kern0pt}generic\ pre{\isacharunderscore}{\kern0pt}post\ BooleanParameter{\isacharparenright}{\kern0pt}\isanewline}%
\SNIP{lemma:BooleanParameter-allInstances-generic-oclIsTypeOfBooleanParameter-5}{%
\ \ \ \ \ \ \ \ \ \ \ \ \ \ \ \ \ \ {\isacharminus}{\kern0pt}{\isachargreater}{\kern0pt}forAll\isactrlsub S\isactrlsub e\isactrlsub t{\isacharparenleft}{\kern0pt}X\ {\isacharbar}{\kern0pt}\ X\ {\isachardot}{\kern0pt}oclIsTypeOf{\isacharparenleft}{\kern0pt}BooleanParameter{\isacharparenright}{\kern0pt}{\isacharparenright}{\kern0pt}{\isacharparenright}{\kern0pt}{\isachardoublequoteclose}\isadelimproof
\endisadelimproof
\isanewline}%
\SNIP{lemma:BooleanParameter-allInstances-generic-oclIsTypeOfBooleanParameter-6}{%
\isadelimproof
\ \ \endisadelimproof
\isatagproof
\isakeywordONE{unfolding}\isamarkupfalse%
\ OclAllInstances{\isacharunderscore}{\kern0pt}generic{\isacharunderscore}{\kern0pt}defined{\isacharbrackleft}{\kern0pt}simplified\ OclValid{\isacharunderscore}{\kern0pt}def{\isacharbrackright}{\kern0pt}\ UML{\isacharunderscore}{\kern0pt}Set{\isachardot}{\kern0pt}OclForall{\isacharunderscore}{\kern0pt}def%
\endisatagproof
\isanewline}%
\SNIP{lemma:BooleanParameter-allInstances-generic-oclIsTypeOfBooleanParameter-7}{%
\isatagproof
\ \ \isakeywordONE{unfolding}\isamarkupfalse%
\ OclAllInstances{\isacharunderscore}{\kern0pt}generic{\isacharunderscore}{\kern0pt}def\ OclValid{\isacharunderscore}{\kern0pt}def\ OclIsTypeOf\isactrlsub B\isactrlsub o\isactrlsub o\isactrlsub l\isactrlsub e\isactrlsub a\isactrlsub n\isactrlsub P\isactrlsub a\isactrlsub r\isactrlsub a\isactrlsub m\isactrlsub e\isactrlsub t\isactrlsub e\isactrlsub r{\isacharunderscore}{\kern0pt}BooleanParameter%
\endisatagproof
\isanewline}%
\SNIP{lemma:BooleanParameter-allInstances-generic-oclIsTypeOfBooleanParameter-8}{%
\isatagproof
\ \ \isakeywordONE{apply}\isamarkupfalse%
{\isacharparenleft}{\kern0pt}subst\ {\isacharparenleft}{\kern0pt}{\isadigit{1}}\ {\isadigit{2}}\ {\isadigit{3}}{\isacharparenright}{\kern0pt}\ Abs{\isacharunderscore}{\kern0pt}Set\isactrlsub b\isactrlsub a\isactrlsub s\isactrlsub e{\isacharunderscore}{\kern0pt}inverse{\isacharparenright}{\kern0pt}%
\endisatagproof
\isanewline}%
\SNIP{lemma:BooleanParameter-allInstances-generic-oclIsTypeOfBooleanParameter-9}{%
\isatagproof
\ \ \isakeywordONE{by}\isamarkupfalse%
\ {\isacharparenleft}{\kern0pt}simp\ add{\isacharcolon}{\kern0pt}\ bot{\isacharunderscore}{\kern0pt}option{\isacharunderscore}{\kern0pt}def{\isacharcomma}{\kern0pt}\ simp{\isacharparenright}{\kern0pt}\endisatagproof
\isadelimproof
\endisadelimproof
}%
\SNIP{lemma:BrakeSystem-allInstances-at-post-oclIsTypeOfBrakeSystem-0}{%
\setisabellecontext{Brake{\isacharunderscore}{\kern0pt}System}%
\isakeywordONE{lemma}\isamarkupfalse%
\ BrakeSystem{\isacharunderscore}{\kern0pt}allInstances{\isacharunderscore}{\kern0pt}at{\isacharunderscore}{\kern0pt}post{\isacharunderscore}{\kern0pt}oclIsTypeOf\isactrlsub B\isactrlsub r\isactrlsub a\isactrlsub k\isactrlsub e\isactrlsub S\isactrlsub y\isactrlsub s\isactrlsub t\isactrlsub e\isactrlsub m{\isacharcolon}{\kern0pt}\isanewline}%
\SNIP{lemma:BrakeSystem-allInstances-at-post-oclIsTypeOfBrakeSystem-1}{%
\ \ \isakeywordTWO{fixes}\ {\isasymtau}\ {\isacharcolon}{\kern0pt}{\isacharcolon}{\kern0pt}\ {\isachardoublequoteopen}{\isasymAA}\ st{\isachardoublequoteclose}\isanewline}%
\SNIP{lemma:BrakeSystem-allInstances-at-post-oclIsTypeOfBrakeSystem-2}{%
\ \ \isakeywordTWO{shows}\ {\isachardoublequoteopen}{\isasymtau}\ {\isasymTurnstile}\ {\isacharparenleft}{\kern0pt}BrakeSystem\ {\isachardot}{\kern0pt}allInstances{\isacharparenleft}{\kern0pt}{\isacharparenright}{\kern0pt}{\isacharminus}{\kern0pt}{\isachargreater}{\kern0pt}forAll\isactrlsub S\isactrlsub e\isactrlsub t{\isacharparenleft}{\kern0pt}X\ {\isacharbar}{\kern0pt}\ X\ {\isachardot}{\kern0pt}oclIsTypeOf{\isacharparenleft}{\kern0pt}BrakeSystem{\isacharparenright}{\kern0pt}{\isacharparenright}{\kern0pt}{\isacharparenright}{\kern0pt}{\isachardoublequoteclose}\isadelimproof
\endisadelimproof
\isanewline}%
\SNIP{lemma:BrakeSystem-allInstances-at-post-oclIsTypeOfBrakeSystem-3}{%
\isadelimproof
\ \ \endisadelimproof
\isatagproof
\isakeywordONE{unfolding}\isamarkupfalse%
\ OclAllInstances{\isacharunderscore}{\kern0pt}at{\isacharunderscore}{\kern0pt}post{\isacharunderscore}{\kern0pt}def%
\endisatagproof
\isanewline}%
\SNIP{lemma:BrakeSystem-allInstances-at-post-oclIsTypeOfBrakeSystem-4}{%
\isatagproof
\ \ \isakeywordONE{by}\isamarkupfalse%
{\isacharparenleft}{\kern0pt}rule\ BrakeSystem{\isacharunderscore}{\kern0pt}allInstances{\isacharunderscore}{\kern0pt}generic{\isacharunderscore}{\kern0pt}oclIsTypeOf\isactrlsub B\isactrlsub r\isactrlsub a\isactrlsub k\isactrlsub e\isactrlsub S\isactrlsub y\isactrlsub s\isactrlsub t\isactrlsub e\isactrlsub m{\isacharparenright}{\kern0pt}\endisatagproof
\isadelimproof
\endisadelimproof
}%
\SNIP{lemma:BrakeComponent-allInstances-at-post-oclIsTypeOfBrakeComponent-0}{%
\setisabellecontext{Brake{\isacharunderscore}{\kern0pt}System}%
\isakeywordONE{lemma}\isamarkupfalse%
\ BrakeComponent{\isacharunderscore}{\kern0pt}allInstances{\isacharunderscore}{\kern0pt}at{\isacharunderscore}{\kern0pt}post{\isacharunderscore}{\kern0pt}oclIsTypeOf\isactrlsub B\isactrlsub r\isactrlsub a\isactrlsub k\isactrlsub e\isactrlsub C\isactrlsub o\isactrlsub m\isactrlsub p\isactrlsub o\isactrlsub n\isactrlsub e\isactrlsub n\isactrlsub t{\isacharcolon}{\kern0pt}\isanewline}%
\SNIP{lemma:BrakeComponent-allInstances-at-post-oclIsTypeOfBrakeComponent-1}{%
\ \ \isakeywordTWO{fixes}\ {\isasymtau}\ {\isacharcolon}{\kern0pt}{\isacharcolon}{\kern0pt}\ {\isachardoublequoteopen}{\isasymAA}\ st{\isachardoublequoteclose}\isanewline}%
\SNIP{lemma:BrakeComponent-allInstances-at-post-oclIsTypeOfBrakeComponent-2}{%
\ \ \isakeywordTWO{shows}\ {\isachardoublequoteopen}{\isasymtau}\ {\isasymTurnstile}\ {\isacharparenleft}{\kern0pt}BrakeComponent\ {\isachardot}{\kern0pt}allInstances{\isacharparenleft}{\kern0pt}{\isacharparenright}{\kern0pt}{\isacharminus}{\kern0pt}{\isachargreater}{\kern0pt}forAll\isactrlsub S\isactrlsub e\isactrlsub t{\isacharparenleft}{\kern0pt}X\ {\isacharbar}{\kern0pt}\ X\ {\isachardot}{\kern0pt}oclIsTypeOf{\isacharparenleft}{\kern0pt}BrakeComponent{\isacharparenright}{\kern0pt}{\isacharparenright}{\kern0pt}{\isacharparenright}{\kern0pt}{\isachardoublequoteclose}\isadelimproof
\endisadelimproof
\isanewline}%
\SNIP{lemma:BrakeComponent-allInstances-at-post-oclIsTypeOfBrakeComponent-3}{%
\isadelimproof
\ \ \endisadelimproof
\isatagproof
\isakeywordONE{unfolding}\isamarkupfalse%
\ OclAllInstances{\isacharunderscore}{\kern0pt}at{\isacharunderscore}{\kern0pt}post{\isacharunderscore}{\kern0pt}def%
\endisatagproof
\isanewline}%
\SNIP{lemma:BrakeComponent-allInstances-at-post-oclIsTypeOfBrakeComponent-4}{%
\isatagproof
\ \ \isakeywordONE{by}\isamarkupfalse%
{\isacharparenleft}{\kern0pt}rule\ BrakeComponent{\isacharunderscore}{\kern0pt}allInstances{\isacharunderscore}{\kern0pt}generic{\isacharunderscore}{\kern0pt}oclIsTypeOf\isactrlsub B\isactrlsub r\isactrlsub a\isactrlsub k\isactrlsub e\isactrlsub C\isactrlsub o\isactrlsub m\isactrlsub p\isactrlsub o\isactrlsub n\isactrlsub e\isactrlsub n\isactrlsub t{\isacharparenright}{\kern0pt}\endisatagproof
\isadelimproof
\endisadelimproof
}%
\SNIP{lemma:ABSSensor-allInstances-at-post-oclIsTypeOfBrakeSystem-0}{%
\setisabellecontext{Brake{\isacharunderscore}{\kern0pt}System}%
\isakeywordONE{lemma}\isamarkupfalse%
\ ABSSensor{\isacharunderscore}{\kern0pt}allInstances{\isacharunderscore}{\kern0pt}at{\isacharunderscore}{\kern0pt}post{\isacharunderscore}{\kern0pt}oclIsTypeOf\isactrlsub B\isactrlsub r\isactrlsub a\isactrlsub k\isactrlsub e\isactrlsub S\isactrlsub y\isactrlsub s\isactrlsub t\isactrlsub e\isactrlsub m{\isacharcolon}{\kern0pt}\isanewline}%
\SNIP{lemma:ABSSensor-allInstances-at-post-oclIsTypeOfBrakeSystem-1}{%
\ \ \isakeywordTWO{fixes}\ {\isasymtau}\ {\isacharcolon}{\kern0pt}{\isacharcolon}{\kern0pt}\ {\isachardoublequoteopen}{\isasymAA}\ st{\isachardoublequoteclose}\isanewline}%
\SNIP{lemma:ABSSensor-allInstances-at-post-oclIsTypeOfBrakeSystem-2}{%
\ \ \isakeywordTWO{shows}\ {\isachardoublequoteopen}{\isasymtau}\ {\isasymTurnstile}\ {\isacharparenleft}{\kern0pt}ABSSensor\ {\isachardot}{\kern0pt}allInstances{\isacharparenleft}{\kern0pt}{\isacharparenright}{\kern0pt}{\isacharminus}{\kern0pt}{\isachargreater}{\kern0pt}forAll\isactrlsub S\isactrlsub e\isactrlsub t{\isacharparenleft}{\kern0pt}X\ {\isacharbar}{\kern0pt}\ X\ {\isachardot}{\kern0pt}oclIsTypeOf{\isacharparenleft}{\kern0pt}ABSSensor{\isacharparenright}{\kern0pt}{\isacharparenright}{\kern0pt}{\isacharparenright}{\kern0pt}{\isachardoublequoteclose}\isadelimproof
\endisadelimproof
\isanewline}%
\SNIP{lemma:ABSSensor-allInstances-at-post-oclIsTypeOfBrakeSystem-3}{%
\isadelimproof
\ \ \endisadelimproof
\isatagproof
\isakeywordONE{unfolding}\isamarkupfalse%
\ OclAllInstances{\isacharunderscore}{\kern0pt}at{\isacharunderscore}{\kern0pt}post{\isacharunderscore}{\kern0pt}def%
\endisatagproof
\isanewline}%
\SNIP{lemma:ABSSensor-allInstances-at-post-oclIsTypeOfBrakeSystem-4}{%
\isatagproof
\ \ \isakeywordONE{by}\isamarkupfalse%
{\isacharparenleft}{\kern0pt}rule\ ABSSensor{\isacharunderscore}{\kern0pt}allInstances{\isacharunderscore}{\kern0pt}generic{\isacharunderscore}{\kern0pt}oclIsTypeOf\isactrlsub A\isactrlsub B\isactrlsub S\isactrlsub S\isactrlsub e\isactrlsub n\isactrlsub s\isactrlsub o\isactrlsub r{\isacharparenright}{\kern0pt}\endisatagproof
\isadelimproof
\endisadelimproof
}%
\SNIP{lemma:BrakeCaliper-allInstances-at-post-oclIsTypeOfBrakeCaliper-0}{%
\setisabellecontext{Brake{\isacharunderscore}{\kern0pt}System}%
\isakeywordONE{lemma}\isamarkupfalse%
\ BrakeCaliper{\isacharunderscore}{\kern0pt}allInstances{\isacharunderscore}{\kern0pt}at{\isacharunderscore}{\kern0pt}post{\isacharunderscore}{\kern0pt}oclIsTypeOf\isactrlsub B\isactrlsub r\isactrlsub a\isactrlsub k\isactrlsub e\isactrlsub C\isactrlsub a\isactrlsub l\isactrlsub i\isactrlsub p\isactrlsub e\isactrlsub r{\isacharcolon}{\kern0pt}\isanewline}%
\SNIP{lemma:BrakeCaliper-allInstances-at-post-oclIsTypeOfBrakeCaliper-1}{%
\ \ \isakeywordTWO{fixes}\ {\isasymtau}\ {\isacharcolon}{\kern0pt}{\isacharcolon}{\kern0pt}\ {\isachardoublequoteopen}{\isasymAA}\ st{\isachardoublequoteclose}\isanewline}%
\SNIP{lemma:BrakeCaliper-allInstances-at-post-oclIsTypeOfBrakeCaliper-2}{%
\ \ \isakeywordTWO{shows}\ {\isachardoublequoteopen}{\isasymtau}\ {\isasymTurnstile}\ {\isacharparenleft}{\kern0pt}BrakeCaliper\ {\isachardot}{\kern0pt}allInstances{\isacharparenleft}{\kern0pt}{\isacharparenright}{\kern0pt}{\isacharminus}{\kern0pt}{\isachargreater}{\kern0pt}forAll\isactrlsub S\isactrlsub e\isactrlsub t{\isacharparenleft}{\kern0pt}X\ {\isacharbar}{\kern0pt}\ X\ {\isachardot}{\kern0pt}oclIsTypeOf{\isacharparenleft}{\kern0pt}BrakeCaliper{\isacharparenright}{\kern0pt}{\isacharparenright}{\kern0pt}{\isacharparenright}{\kern0pt}{\isachardoublequoteclose}\isadelimproof
\endisadelimproof
\isanewline}%
\SNIP{lemma:BrakeCaliper-allInstances-at-post-oclIsTypeOfBrakeCaliper-3}{%
\isadelimproof
\ \ \endisadelimproof
\isatagproof
\isakeywordONE{unfolding}\isamarkupfalse%
\ OclAllInstances{\isacharunderscore}{\kern0pt}at{\isacharunderscore}{\kern0pt}post{\isacharunderscore}{\kern0pt}def%
\endisatagproof
\isanewline}%
\SNIP{lemma:BrakeCaliper-allInstances-at-post-oclIsTypeOfBrakeCaliper-4}{%
\isatagproof
\ \ \isakeywordONE{by}\isamarkupfalse%
{\isacharparenleft}{\kern0pt}rule\ BrakeCaliper{\isacharunderscore}{\kern0pt}allInstances{\isacharunderscore}{\kern0pt}generic{\isacharunderscore}{\kern0pt}oclIsTypeOf\isactrlsub B\isactrlsub r\isactrlsub a\isactrlsub k\isactrlsub e\isactrlsub C\isactrlsub a\isactrlsub l\isactrlsub i\isactrlsub p\isactrlsub e\isactrlsub r{\isacharparenright}{\kern0pt}\endisatagproof
\isadelimproof
\endisadelimproof
}%
\SNIP{lemma:BrakeHose-allInstances-at-post-oclIsTypeOfBrakeHose-0}{%
\setisabellecontext{Brake{\isacharunderscore}{\kern0pt}System}%
\isakeywordONE{lemma}\isamarkupfalse%
\ BrakeHose{\isacharunderscore}{\kern0pt}allInstances{\isacharunderscore}{\kern0pt}at{\isacharunderscore}{\kern0pt}post{\isacharunderscore}{\kern0pt}oclIsTypeOf\isactrlsub B\isactrlsub r\isactrlsub a\isactrlsub k\isactrlsub e\isactrlsub H\isactrlsub o\isactrlsub s\isactrlsub e{\isacharcolon}{\kern0pt}\isanewline}%
\SNIP{lemma:BrakeHose-allInstances-at-post-oclIsTypeOfBrakeHose-1}{%
\ \ \isakeywordTWO{fixes}\ {\isasymtau}\ {\isacharcolon}{\kern0pt}{\isacharcolon}{\kern0pt}\ {\isachardoublequoteopen}{\isasymAA}\ st{\isachardoublequoteclose}\isanewline}%
\SNIP{lemma:BrakeHose-allInstances-at-post-oclIsTypeOfBrakeHose-2}{%
\ \ \isakeywordTWO{shows}\ {\isachardoublequoteopen}{\isasymtau}\ {\isasymTurnstile}\ {\isacharparenleft}{\kern0pt}BrakeHose\ {\isachardot}{\kern0pt}allInstances{\isacharparenleft}{\kern0pt}{\isacharparenright}{\kern0pt}{\isacharminus}{\kern0pt}{\isachargreater}{\kern0pt}forAll\isactrlsub S\isactrlsub e\isactrlsub t{\isacharparenleft}{\kern0pt}X\ {\isacharbar}{\kern0pt}\ X\ {\isachardot}{\kern0pt}oclIsTypeOf{\isacharparenleft}{\kern0pt}BrakeHose{\isacharparenright}{\kern0pt}{\isacharparenright}{\kern0pt}{\isacharparenright}{\kern0pt}{\isachardoublequoteclose}\isadelimproof
\endisadelimproof
\isanewline}%
\SNIP{lemma:BrakeHose-allInstances-at-post-oclIsTypeOfBrakeHose-3}{%
\isadelimproof
\ \ \endisadelimproof
\isatagproof
\isakeywordONE{unfolding}\isamarkupfalse%
\ OclAllInstances{\isacharunderscore}{\kern0pt}at{\isacharunderscore}{\kern0pt}post{\isacharunderscore}{\kern0pt}def%
\endisatagproof
\isanewline}%
\SNIP{lemma:BrakeHose-allInstances-at-post-oclIsTypeOfBrakeHose-4}{%
\isatagproof
\ \ \isakeywordONE{by}\isamarkupfalse%
{\isacharparenleft}{\kern0pt}rule\ BrakeHose{\isacharunderscore}{\kern0pt}allInstances{\isacharunderscore}{\kern0pt}generic{\isacharunderscore}{\kern0pt}oclIsTypeOf\isactrlsub B\isactrlsub r\isactrlsub a\isactrlsub k\isactrlsub e\isactrlsub H\isactrlsub o\isactrlsub s\isactrlsub e{\isacharparenright}{\kern0pt}\endisatagproof
\isadelimproof
\endisadelimproof
}%
\SNIP{lemma:BrakeDisk-allInstances-at-post-oclIsTypeOfBrakeDisk-0}{%
\setisabellecontext{Brake{\isacharunderscore}{\kern0pt}System}%
\isakeywordONE{lemma}\isamarkupfalse%
\ BrakeDisk{\isacharunderscore}{\kern0pt}allInstances{\isacharunderscore}{\kern0pt}at{\isacharunderscore}{\kern0pt}post{\isacharunderscore}{\kern0pt}oclIsTypeOf\isactrlsub B\isactrlsub r\isactrlsub a\isactrlsub k\isactrlsub e\isactrlsub D\isactrlsub i\isactrlsub s\isactrlsub k{\isacharcolon}{\kern0pt}\isanewline}%
\SNIP{lemma:BrakeDisk-allInstances-at-post-oclIsTypeOfBrakeDisk-1}{%
\ \ \isakeywordTWO{fixes}\ {\isasymtau}\ {\isacharcolon}{\kern0pt}{\isacharcolon}{\kern0pt}\ {\isachardoublequoteopen}{\isasymAA}\ st{\isachardoublequoteclose}\isanewline}%
\SNIP{lemma:BrakeDisk-allInstances-at-post-oclIsTypeOfBrakeDisk-2}{%
\ \ \isakeywordTWO{shows}\ {\isachardoublequoteopen}{\isasymtau}\ {\isasymTurnstile}\ {\isacharparenleft}{\kern0pt}BrakeDisk\ {\isachardot}{\kern0pt}allInstances{\isacharparenleft}{\kern0pt}{\isacharparenright}{\kern0pt}{\isacharminus}{\kern0pt}{\isachargreater}{\kern0pt}forAll\isactrlsub S\isactrlsub e\isactrlsub t{\isacharparenleft}{\kern0pt}X\ {\isacharbar}{\kern0pt}\ X\ {\isachardot}{\kern0pt}oclIsTypeOf{\isacharparenleft}{\kern0pt}BrakeDisk{\isacharparenright}{\kern0pt}{\isacharparenright}{\kern0pt}{\isacharparenright}{\kern0pt}{\isachardoublequoteclose}\isadelimproof
\endisadelimproof
\isanewline}%
\SNIP{lemma:BrakeDisk-allInstances-at-post-oclIsTypeOfBrakeDisk-3}{%
\isadelimproof
\ \ \endisadelimproof
\isatagproof
\isakeywordONE{unfolding}\isamarkupfalse%
\ OclAllInstances{\isacharunderscore}{\kern0pt}at{\isacharunderscore}{\kern0pt}post{\isacharunderscore}{\kern0pt}def%
\endisatagproof
\isanewline}%
\SNIP{lemma:BrakeDisk-allInstances-at-post-oclIsTypeOfBrakeDisk-4}{%
\isatagproof
\ \ \isakeywordONE{by}\isamarkupfalse%
{\isacharparenleft}{\kern0pt}rule\ BrakeDisk{\isacharunderscore}{\kern0pt}allInstances{\isacharunderscore}{\kern0pt}generic{\isacharunderscore}{\kern0pt}oclIsTypeOf\isactrlsub B\isactrlsub r\isactrlsub a\isactrlsub k\isactrlsub e\isactrlsub D\isactrlsub i\isactrlsub s\isactrlsub k{\isacharparenright}{\kern0pt}\endisatagproof
\isadelimproof
\endisadelimproof
}%
\SNIP{lemma:BrakePad-allInstances-at-post-oclIsTypeOfBrakePad-0}{%
\setisabellecontext{Brake{\isacharunderscore}{\kern0pt}System}%
\isakeywordONE{lemma}\isamarkupfalse%
\ BrakePad{\isacharunderscore}{\kern0pt}allInstances{\isacharunderscore}{\kern0pt}at{\isacharunderscore}{\kern0pt}post{\isacharunderscore}{\kern0pt}oclIsTypeOf\isactrlsub B\isactrlsub r\isactrlsub a\isactrlsub k\isactrlsub e\isactrlsub P\isactrlsub a\isactrlsub d{\isacharcolon}{\kern0pt}\isanewline}%
\SNIP{lemma:BrakePad-allInstances-at-post-oclIsTypeOfBrakePad-1}{%
\ \ \isakeywordTWO{fixes}\ {\isasymtau}\ {\isacharcolon}{\kern0pt}{\isacharcolon}{\kern0pt}\ {\isachardoublequoteopen}{\isasymAA}\ st{\isachardoublequoteclose}\isanewline}%
\SNIP{lemma:BrakePad-allInstances-at-post-oclIsTypeOfBrakePad-2}{%
\ \ \isakeywordTWO{shows}\ {\isachardoublequoteopen}{\isasymtau}\ {\isasymTurnstile}\ {\isacharparenleft}{\kern0pt}BrakePad\ {\isachardot}{\kern0pt}allInstances{\isacharparenleft}{\kern0pt}{\isacharparenright}{\kern0pt}{\isacharminus}{\kern0pt}{\isachargreater}{\kern0pt}forAll\isactrlsub S\isactrlsub e\isactrlsub t{\isacharparenleft}{\kern0pt}X\ {\isacharbar}{\kern0pt}\ X\ {\isachardot}{\kern0pt}oclIsTypeOf{\isacharparenleft}{\kern0pt}BrakePad{\isacharparenright}{\kern0pt}{\isacharparenright}{\kern0pt}{\isacharparenright}{\kern0pt}{\isachardoublequoteclose}\isadelimproof
\endisadelimproof
\isanewline}%
\SNIP{lemma:BrakePad-allInstances-at-post-oclIsTypeOfBrakePad-3}{%
\isadelimproof
\ \ \endisadelimproof
\isatagproof
\isakeywordONE{unfolding}\isamarkupfalse%
\ OclAllInstances{\isacharunderscore}{\kern0pt}at{\isacharunderscore}{\kern0pt}post{\isacharunderscore}{\kern0pt}def%
\endisatagproof
\isanewline}%
\SNIP{lemma:BrakePad-allInstances-at-post-oclIsTypeOfBrakePad-4}{%
\isatagproof
\ \ \isakeywordONE{by}\isamarkupfalse%
{\isacharparenleft}{\kern0pt}rule\ BrakePad{\isacharunderscore}{\kern0pt}allInstances{\isacharunderscore}{\kern0pt}generic{\isacharunderscore}{\kern0pt}oclIsTypeOf\isactrlsub B\isactrlsub r\isactrlsub a\isactrlsub k\isactrlsub e\isactrlsub P\isactrlsub a\isactrlsub d{\isacharparenright}{\kern0pt}\endisatagproof
\isadelimproof
\endisadelimproof
}%
\SNIP{lemma:CAD-Model-allInstances-at-post-oclIsTypeOfCAD-Model-0}{%
\setisabellecontext{Brake{\isacharunderscore}{\kern0pt}System}%
\isakeywordONE{lemma}\isamarkupfalse%
\ CAD{\isacharunderscore}{\kern0pt}Model{\isacharunderscore}{\kern0pt}allInstances{\isacharunderscore}{\kern0pt}at{\isacharunderscore}{\kern0pt}post{\isacharunderscore}{\kern0pt}oclIsTypeOf\isactrlsub C\isactrlsub A\isactrlsub D\isactrlsub {\isacharunderscore}{\kern0pt}\isactrlsub M\isactrlsub o\isactrlsub d\isactrlsub e\isactrlsub l{\isacharcolon}{\kern0pt}\isanewline}%
\SNIP{lemma:CAD-Model-allInstances-at-post-oclIsTypeOfCAD-Model-1}{%
\ \ \isakeywordTWO{fixes}\ {\isasymtau}\ {\isacharcolon}{\kern0pt}{\isacharcolon}{\kern0pt}\ {\isachardoublequoteopen}{\isasymAA}\ st{\isachardoublequoteclose}\isanewline}%
\SNIP{lemma:CAD-Model-allInstances-at-post-oclIsTypeOfCAD-Model-2}{%
\ \ \isakeywordTWO{shows}\ {\isachardoublequoteopen}{\isasymtau}\ {\isasymTurnstile}\ {\isacharparenleft}{\kern0pt}CAD{\isacharunderscore}{\kern0pt}Model\ {\isachardot}{\kern0pt}allInstances{\isacharparenleft}{\kern0pt}{\isacharparenright}{\kern0pt}{\isacharminus}{\kern0pt}{\isachargreater}{\kern0pt}forAll\isactrlsub S\isactrlsub e\isactrlsub t{\isacharparenleft}{\kern0pt}X\ {\isacharbar}{\kern0pt}\ X\ {\isachardot}{\kern0pt}oclIsTypeOf{\isacharparenleft}{\kern0pt}CAD{\isacharunderscore}{\kern0pt}Model{\isacharparenright}{\kern0pt}{\isacharparenright}{\kern0pt}{\isacharparenright}{\kern0pt}{\isachardoublequoteclose}\isadelimproof
\endisadelimproof
\isanewline}%
\SNIP{lemma:CAD-Model-allInstances-at-post-oclIsTypeOfCAD-Model-3}{%
\isadelimproof
\ \ \endisadelimproof
\isatagproof
\isakeywordONE{unfolding}\isamarkupfalse%
\ OclAllInstances{\isacharunderscore}{\kern0pt}at{\isacharunderscore}{\kern0pt}post{\isacharunderscore}{\kern0pt}def%
\endisatagproof
\isanewline}%
\SNIP{lemma:CAD-Model-allInstances-at-post-oclIsTypeOfCAD-Model-4}{%
\isatagproof
\ \ \isakeywordONE{by}\isamarkupfalse%
{\isacharparenleft}{\kern0pt}rule\ CAD{\isacharunderscore}{\kern0pt}Model{\isacharunderscore}{\kern0pt}allInstances{\isacharunderscore}{\kern0pt}generic{\isacharunderscore}{\kern0pt}oclIsTypeOf\isactrlsub C\isactrlsub A\isactrlsub D\isactrlsub {\isacharunderscore}{\kern0pt}\isactrlsub M\isactrlsub o\isactrlsub d\isactrlsub e\isactrlsub l{\isacharparenright}{\kern0pt}\endisatagproof
\isadelimproof
\endisadelimproof
}%
\SNIP{lemma:Namespace-allInstances-at-post-oclIsTypeOfNamespace-0}{%
\setisabellecontext{Brake{\isacharunderscore}{\kern0pt}System}%
\isakeywordONE{lemma}\isamarkupfalse%
\ Namespace{\isacharunderscore}{\kern0pt}allInstances{\isacharunderscore}{\kern0pt}at{\isacharunderscore}{\kern0pt}post{\isacharunderscore}{\kern0pt}oclIsTypeOf\isactrlsub N\isactrlsub a\isactrlsub m\isactrlsub e\isactrlsub s\isactrlsub p\isactrlsub a\isactrlsub c\isactrlsub e{\isacharcolon}{\kern0pt}\isanewline}%
\SNIP{lemma:Namespace-allInstances-at-post-oclIsTypeOfNamespace-1}{%
\ \ \isakeywordTWO{fixes}\ {\isasymtau}\ {\isacharcolon}{\kern0pt}{\isacharcolon}{\kern0pt}\ {\isachardoublequoteopen}{\isasymAA}\ st{\isachardoublequoteclose}\isanewline}%
\SNIP{lemma:Namespace-allInstances-at-post-oclIsTypeOfNamespace-2}{%
\ \ \isakeywordTWO{shows}\ {\isachardoublequoteopen}{\isasymtau}\ {\isasymTurnstile}\ {\isacharparenleft}{\kern0pt}Namespace\ {\isachardot}{\kern0pt}allInstances{\isacharparenleft}{\kern0pt}{\isacharparenright}{\kern0pt}{\isacharminus}{\kern0pt}{\isachargreater}{\kern0pt}forAll\isactrlsub S\isactrlsub e\isactrlsub t{\isacharparenleft}{\kern0pt}X\ {\isacharbar}{\kern0pt}\ X\ {\isachardot}{\kern0pt}oclIsTypeOf{\isacharparenleft}{\kern0pt}Namespace{\isacharparenright}{\kern0pt}{\isacharparenright}{\kern0pt}{\isacharparenright}{\kern0pt}{\isachardoublequoteclose}\isadelimproof
\endisadelimproof
\isanewline}%
\SNIP{lemma:Namespace-allInstances-at-post-oclIsTypeOfNamespace-3}{%
\isadelimproof
\ \ \endisadelimproof
\isatagproof
\isakeywordONE{unfolding}\isamarkupfalse%
\ OclAllInstances{\isacharunderscore}{\kern0pt}at{\isacharunderscore}{\kern0pt}post{\isacharunderscore}{\kern0pt}def%
\endisatagproof
\isanewline}%
\SNIP{lemma:Namespace-allInstances-at-post-oclIsTypeOfNamespace-4}{%
\isatagproof
\ \ \isakeywordONE{by}\isamarkupfalse%
{\isacharparenleft}{\kern0pt}rule\ Namespace{\isacharunderscore}{\kern0pt}allInstances{\isacharunderscore}{\kern0pt}generic{\isacharunderscore}{\kern0pt}oclIsTypeOf\isactrlsub N\isactrlsub a\isactrlsub m\isactrlsub e\isactrlsub s\isactrlsub p\isactrlsub a\isactrlsub c\isactrlsub e{\isacharparenright}{\kern0pt}\endisatagproof
\isadelimproof
\endisadelimproof
}%
\SNIP{lemma:Parameter-allInstances-at-post-oclIsTypeOfParameter-0}{%
\setisabellecontext{Brake{\isacharunderscore}{\kern0pt}System}%
\isakeywordONE{lemma}\isamarkupfalse%
\ Parameter{\isacharunderscore}{\kern0pt}allInstances{\isacharunderscore}{\kern0pt}at{\isacharunderscore}{\kern0pt}post{\isacharunderscore}{\kern0pt}oclIsTypeOf\isactrlsub P\isactrlsub a\isactrlsub r\isactrlsub a\isactrlsub m\isactrlsub e\isactrlsub t\isactrlsub e\isactrlsub r{\isacharcolon}{\kern0pt}\isanewline}%
\SNIP{lemma:Parameter-allInstances-at-post-oclIsTypeOfParameter-1}{%
\ \ \isakeywordTWO{fixes}\ {\isasymtau}\ {\isacharcolon}{\kern0pt}{\isacharcolon}{\kern0pt}\ {\isachardoublequoteopen}{\isasymAA}\ st{\isachardoublequoteclose}\isanewline}%
\SNIP{lemma:Parameter-allInstances-at-post-oclIsTypeOfParameter-2}{%
\ \ \isakeywordTWO{shows}\ {\isachardoublequoteopen}{\isasymtau}\ {\isasymTurnstile}\ {\isacharparenleft}{\kern0pt}Parameter\ {\isachardot}{\kern0pt}allInstances{\isacharparenleft}{\kern0pt}{\isacharparenright}{\kern0pt}{\isacharminus}{\kern0pt}{\isachargreater}{\kern0pt}forAll\isactrlsub S\isactrlsub e\isactrlsub t{\isacharparenleft}{\kern0pt}X\ {\isacharbar}{\kern0pt}\ X\ {\isachardot}{\kern0pt}oclIsTypeOf{\isacharparenleft}{\kern0pt}Parameter{\isacharparenright}{\kern0pt}{\isacharparenright}{\kern0pt}{\isacharparenright}{\kern0pt}{\isachardoublequoteclose}\isadelimproof
\endisadelimproof
\isanewline}%
\SNIP{lemma:Parameter-allInstances-at-post-oclIsTypeOfParameter-3}{%
\isadelimproof
\ \ \endisadelimproof
\isatagproof
\isakeywordONE{unfolding}\isamarkupfalse%
\ OclAllInstances{\isacharunderscore}{\kern0pt}at{\isacharunderscore}{\kern0pt}post{\isacharunderscore}{\kern0pt}def%
\endisatagproof
\isanewline}%
\SNIP{lemma:Parameter-allInstances-at-post-oclIsTypeOfParameter-4}{%
\isatagproof
\ \ \isakeywordONE{by}\isamarkupfalse%
{\isacharparenleft}{\kern0pt}rule\ Parameter{\isacharunderscore}{\kern0pt}allInstances{\isacharunderscore}{\kern0pt}generic{\isacharunderscore}{\kern0pt}oclIsTypeOf\isactrlsub P\isactrlsub a\isactrlsub r\isactrlsub a\isactrlsub m\isactrlsub e\isactrlsub t\isactrlsub e\isactrlsub r{\isacharparenright}{\kern0pt}\endisatagproof
\isadelimproof
\endisadelimproof
}%
\SNIP{lemma:NumericParameter-allInstances-at-post-oclIsTypeOfNumericParameter-0}{%
\setisabellecontext{Brake{\isacharunderscore}{\kern0pt}System}%
\isakeywordONE{lemma}\isamarkupfalse%
\ NumericParameter{\isacharunderscore}{\kern0pt}allInstances{\isacharunderscore}{\kern0pt}at{\isacharunderscore}{\kern0pt}post{\isacharunderscore}{\kern0pt}oclIsTypeOf\isactrlsub N\isactrlsub u\isactrlsub m\isactrlsub e\isactrlsub r\isactrlsub i\isactrlsub c\isactrlsub P\isactrlsub a\isactrlsub r\isactrlsub a\isactrlsub m\isactrlsub e\isactrlsub t\isactrlsub e\isactrlsub r{\isacharcolon}{\kern0pt}\isanewline}%
\SNIP{lemma:NumericParameter-allInstances-at-post-oclIsTypeOfNumericParameter-1}{%
\ \ \isakeywordTWO{fixes}\ {\isasymtau}\ {\isacharcolon}{\kern0pt}{\isacharcolon}{\kern0pt}\ {\isachardoublequoteopen}{\isasymAA}\ st{\isachardoublequoteclose}\isanewline}%
\SNIP{lemma:NumericParameter-allInstances-at-post-oclIsTypeOfNumericParameter-2}{%
\ \ \isakeywordTWO{shows}\ {\isachardoublequoteopen}{\isasymtau}\ {\isasymTurnstile}\ {\isacharparenleft}{\kern0pt}NumericParameter\ {\isachardot}{\kern0pt}allInstances{\isacharparenleft}{\kern0pt}{\isacharparenright}{\kern0pt}{\isacharminus}{\kern0pt}{\isachargreater}{\kern0pt}forAll\isactrlsub S\isactrlsub e\isactrlsub t{\isacharparenleft}{\kern0pt}X\ {\isacharbar}{\kern0pt}\ X\ {\isachardot}{\kern0pt}oclIsTypeOf{\isacharparenleft}{\kern0pt}NumericParameter{\isacharparenright}{\kern0pt}{\isacharparenright}{\kern0pt}{\isacharparenright}{\kern0pt}{\isachardoublequoteclose}\isadelimproof
\endisadelimproof
\isanewline}%
\SNIP{lemma:NumericParameter-allInstances-at-post-oclIsTypeOfNumericParameter-3}{%
\isadelimproof
\ \ \endisadelimproof
\isatagproof
\isakeywordONE{unfolding}\isamarkupfalse%
\ OclAllInstances{\isacharunderscore}{\kern0pt}at{\isacharunderscore}{\kern0pt}post{\isacharunderscore}{\kern0pt}def%
\endisatagproof
\isanewline}%
\SNIP{lemma:NumericParameter-allInstances-at-post-oclIsTypeOfNumericParameter-4}{%
\isatagproof
\ \ \isakeywordONE{by}\isamarkupfalse%
{\isacharparenleft}{\kern0pt}rule\ NumericParameter{\isacharunderscore}{\kern0pt}allInstances{\isacharunderscore}{\kern0pt}generic{\isacharunderscore}{\kern0pt}oclIsTypeOf\isactrlsub N\isactrlsub u\isactrlsub m\isactrlsub e\isactrlsub r\isactrlsub i\isactrlsub c\isactrlsub P\isactrlsub a\isactrlsub r\isactrlsub a\isactrlsub m\isactrlsub e\isactrlsub t\isactrlsub e\isactrlsub r{\isacharparenright}{\kern0pt}\endisatagproof
\isadelimproof
\endisadelimproof
}%
\SNIP{lemma:StringParameter-allInstances-at-post-oclIsTypeOfStringParameter-0}{%
\setisabellecontext{Brake{\isacharunderscore}{\kern0pt}System}%
\isakeywordONE{lemma}\isamarkupfalse%
\ StringParameter{\isacharunderscore}{\kern0pt}allInstances{\isacharunderscore}{\kern0pt}at{\isacharunderscore}{\kern0pt}post{\isacharunderscore}{\kern0pt}oclIsTypeOf\isactrlsub S\isactrlsub t\isactrlsub r\isactrlsub i\isactrlsub n\isactrlsub g\isactrlsub P\isactrlsub a\isactrlsub r\isactrlsub a\isactrlsub m\isactrlsub e\isactrlsub t\isactrlsub e\isactrlsub r{\isacharcolon}{\kern0pt}\isanewline}%
\SNIP{lemma:StringParameter-allInstances-at-post-oclIsTypeOfStringParameter-1}{%
\ \ \isakeywordTWO{fixes}\ {\isasymtau}\ {\isacharcolon}{\kern0pt}{\isacharcolon}{\kern0pt}\ {\isachardoublequoteopen}{\isasymAA}\ st{\isachardoublequoteclose}\isanewline}%
\SNIP{lemma:StringParameter-allInstances-at-post-oclIsTypeOfStringParameter-2}{%
\ \ \isakeywordTWO{shows}\ {\isachardoublequoteopen}{\isasymtau}\ {\isasymTurnstile}\ {\isacharparenleft}{\kern0pt}StringParameter\ {\isachardot}{\kern0pt}allInstances{\isacharparenleft}{\kern0pt}{\isacharparenright}{\kern0pt}{\isacharminus}{\kern0pt}{\isachargreater}{\kern0pt}forAll\isactrlsub S\isactrlsub e\isactrlsub t{\isacharparenleft}{\kern0pt}X\ {\isacharbar}{\kern0pt}\ X\ {\isachardot}{\kern0pt}oclIsTypeOf{\isacharparenleft}{\kern0pt}StringParameter{\isacharparenright}{\kern0pt}{\isacharparenright}{\kern0pt}{\isacharparenright}{\kern0pt}{\isachardoublequoteclose}\isadelimproof
\endisadelimproof
\isanewline}%
\SNIP{lemma:StringParameter-allInstances-at-post-oclIsTypeOfStringParameter-3}{%
\isadelimproof
\ \ \endisadelimproof
\isatagproof
\isakeywordONE{unfolding}\isamarkupfalse%
\ OclAllInstances{\isacharunderscore}{\kern0pt}at{\isacharunderscore}{\kern0pt}post{\isacharunderscore}{\kern0pt}def%
\endisatagproof
\isanewline}%
\SNIP{lemma:StringParameter-allInstances-at-post-oclIsTypeOfStringParameter-4}{%
\isatagproof
\ \ \isakeywordONE{by}\isamarkupfalse%
{\isacharparenleft}{\kern0pt}rule\ StringParameter{\isacharunderscore}{\kern0pt}allInstances{\isacharunderscore}{\kern0pt}generic{\isacharunderscore}{\kern0pt}oclIsTypeOf\isactrlsub S\isactrlsub t\isactrlsub r\isactrlsub i\isactrlsub n\isactrlsub g\isactrlsub P\isactrlsub a\isactrlsub r\isactrlsub a\isactrlsub m\isactrlsub e\isactrlsub t\isactrlsub e\isactrlsub r{\isacharparenright}{\kern0pt}\endisatagproof
\isadelimproof
\endisadelimproof
}%
\SNIP{lemma:BooleanParameter-allInstances-at-post-oclIsTypeOfBooleanParameter-0}{%
\setisabellecontext{Brake{\isacharunderscore}{\kern0pt}System}%
\isakeywordONE{lemma}\isamarkupfalse%
\ BooleanParameter{\isacharunderscore}{\kern0pt}allInstances{\isacharunderscore}{\kern0pt}at{\isacharunderscore}{\kern0pt}post{\isacharunderscore}{\kern0pt}oclIsTypeOf\isactrlsub B\isactrlsub o\isactrlsub o\isactrlsub l\isactrlsub e\isactrlsub a\isactrlsub n\isactrlsub P\isactrlsub a\isactrlsub r\isactrlsub a\isactrlsub m\isactrlsub e\isactrlsub t\isactrlsub e\isactrlsub r{\isacharcolon}{\kern0pt}\isanewline}%
\SNIP{lemma:BooleanParameter-allInstances-at-post-oclIsTypeOfBooleanParameter-1}{%
\ \ \isakeywordTWO{fixes}\ {\isasymtau}\ {\isacharcolon}{\kern0pt}{\isacharcolon}{\kern0pt}\ {\isachardoublequoteopen}{\isasymAA}\ st{\isachardoublequoteclose}\isanewline}%
\SNIP{lemma:BooleanParameter-allInstances-at-post-oclIsTypeOfBooleanParameter-2}{%
\ \ \isakeywordTWO{shows}\ {\isachardoublequoteopen}{\isasymtau}\ {\isasymTurnstile}\ {\isacharparenleft}{\kern0pt}BooleanParameter\ {\isachardot}{\kern0pt}allInstances{\isacharparenleft}{\kern0pt}{\isacharparenright}{\kern0pt}{\isacharminus}{\kern0pt}{\isachargreater}{\kern0pt}forAll\isactrlsub S\isactrlsub e\isactrlsub t{\isacharparenleft}{\kern0pt}X\ {\isacharbar}{\kern0pt}\ X\ {\isachardot}{\kern0pt}oclIsTypeOf{\isacharparenleft}{\kern0pt}BooleanParameter{\isacharparenright}{\kern0pt}{\isacharparenright}{\kern0pt}{\isacharparenright}{\kern0pt}{\isachardoublequoteclose}\isadelimproof
\endisadelimproof
\isanewline}%
\SNIP{lemma:BooleanParameter-allInstances-at-post-oclIsTypeOfBooleanParameter-3}{%
\isadelimproof
\ \ \endisadelimproof
\isatagproof
\isakeywordONE{unfolding}\isamarkupfalse%
\ OclAllInstances{\isacharunderscore}{\kern0pt}at{\isacharunderscore}{\kern0pt}post{\isacharunderscore}{\kern0pt}def%
\endisatagproof
\isanewline}%
\SNIP{lemma:BooleanParameter-allInstances-at-post-oclIsTypeOfBooleanParameter-4}{%
\isatagproof
\ \ \isakeywordONE{by}\isamarkupfalse%
{\isacharparenleft}{\kern0pt}rule\ BooleanParameter{\isacharunderscore}{\kern0pt}allInstances{\isacharunderscore}{\kern0pt}generic{\isacharunderscore}{\kern0pt}oclIsTypeOf\isactrlsub B\isactrlsub o\isactrlsub o\isactrlsub l\isactrlsub e\isactrlsub a\isactrlsub n\isactrlsub P\isactrlsub a\isactrlsub r\isactrlsub a\isactrlsub m\isactrlsub e\isactrlsub t\isactrlsub e\isactrlsub r{\isacharparenright}{\kern0pt}\endisatagproof
\isadelimproof
\endisadelimproof
}%
\SNIP{lemma:BrakeSystem-allInstances-at-pre-oclIsTypeOfBrakeSystem-0}{%
\setisabellecontext{Brake{\isacharunderscore}{\kern0pt}System}%
\isakeywordONE{lemma}\isamarkupfalse%
\ BrakeSystem{\isacharunderscore}{\kern0pt}allInstances{\isacharunderscore}{\kern0pt}at{\isacharunderscore}{\kern0pt}pre{\isacharunderscore}{\kern0pt}oclIsTypeOf\isactrlsub B\isactrlsub r\isactrlsub a\isactrlsub k\isactrlsub e\isactrlsub S\isactrlsub y\isactrlsub s\isactrlsub t\isactrlsub e\isactrlsub m{\isacharcolon}{\kern0pt}\isanewline}%
\SNIP{lemma:BrakeSystem-allInstances-at-pre-oclIsTypeOfBrakeSystem-1}{%
\ \ \isakeywordTWO{fixes}\ {\isasymtau}\ {\isacharcolon}{\kern0pt}{\isacharcolon}{\kern0pt}\ {\isachardoublequoteopen}{\isasymAA}\ st{\isachardoublequoteclose}\isanewline}%
\SNIP{lemma:BrakeSystem-allInstances-at-pre-oclIsTypeOfBrakeSystem-2}{%
\ \ \isakeywordTWO{shows}\ {\isachardoublequoteopen}{\isasymtau}\ {\isasymTurnstile}\ {\isacharparenleft}{\kern0pt}BrakeSystem\ {\isachardot}{\kern0pt}allInstances{\isacharat}{\kern0pt}pre{\isacharparenleft}{\kern0pt}{\isacharparenright}{\kern0pt}{\isacharminus}{\kern0pt}{\isachargreater}{\kern0pt}forAll\isactrlsub S\isactrlsub e\isactrlsub t{\isacharparenleft}{\kern0pt}X\ {\isacharbar}{\kern0pt}\ X\ {\isachardot}{\kern0pt}oclIsTypeOf{\isacharparenleft}{\kern0pt}BrakeSystem{\isacharparenright}{\kern0pt}{\isacharparenright}{\kern0pt}{\isacharparenright}{\kern0pt}{\isachardoublequoteclose}\isadelimproof
\endisadelimproof
\isanewline}%
\SNIP{lemma:BrakeSystem-allInstances-at-pre-oclIsTypeOfBrakeSystem-3}{%
\isadelimproof
\ \ \endisadelimproof
\isatagproof
\isakeywordONE{unfolding}\isamarkupfalse%
\ OclAllInstances{\isacharunderscore}{\kern0pt}at{\isacharunderscore}{\kern0pt}pre{\isacharunderscore}{\kern0pt}def%
\endisatagproof
\isanewline}%
\SNIP{lemma:BrakeSystem-allInstances-at-pre-oclIsTypeOfBrakeSystem-4}{%
\isatagproof
\ \ \isakeywordONE{by}\isamarkupfalse%
{\isacharparenleft}{\kern0pt}rule\ BrakeSystem{\isacharunderscore}{\kern0pt}allInstances{\isacharunderscore}{\kern0pt}generic{\isacharunderscore}{\kern0pt}oclIsTypeOf\isactrlsub B\isactrlsub r\isactrlsub a\isactrlsub k\isactrlsub e\isactrlsub S\isactrlsub y\isactrlsub s\isactrlsub t\isactrlsub e\isactrlsub m{\isacharparenright}{\kern0pt}\endisatagproof
\isadelimproof
\endisadelimproof
}%
\SNIP{lemma:BrakeComponent-allInstances-at-pre-oclIsTypeOfBrakeComponent-0}{%
\setisabellecontext{Brake{\isacharunderscore}{\kern0pt}System}%
\isakeywordONE{lemma}\isamarkupfalse%
\ BrakeComponent{\isacharunderscore}{\kern0pt}allInstances{\isacharunderscore}{\kern0pt}at{\isacharunderscore}{\kern0pt}pre{\isacharunderscore}{\kern0pt}oclIsTypeOf\isactrlsub B\isactrlsub r\isactrlsub a\isactrlsub k\isactrlsub e\isactrlsub C\isactrlsub o\isactrlsub m\isactrlsub p\isactrlsub o\isactrlsub n\isactrlsub e\isactrlsub n\isactrlsub t{\isacharcolon}{\kern0pt}\isanewline}%
\SNIP{lemma:BrakeComponent-allInstances-at-pre-oclIsTypeOfBrakeComponent-1}{%
\ \ \isakeywordTWO{fixes}\ {\isasymtau}\ {\isacharcolon}{\kern0pt}{\isacharcolon}{\kern0pt}\ {\isachardoublequoteopen}{\isasymAA}\ st{\isachardoublequoteclose}\isanewline}%
\SNIP{lemma:BrakeComponent-allInstances-at-pre-oclIsTypeOfBrakeComponent-2}{%
\ \ \isakeywordTWO{shows}\ {\isachardoublequoteopen}{\isasymtau}\ {\isasymTurnstile}\ {\isacharparenleft}{\kern0pt}BrakeComponent\ {\isachardot}{\kern0pt}allInstances{\isacharat}{\kern0pt}pre{\isacharparenleft}{\kern0pt}{\isacharparenright}{\kern0pt}{\isacharminus}{\kern0pt}{\isachargreater}{\kern0pt}forAll\isactrlsub S\isactrlsub e\isactrlsub t{\isacharparenleft}{\kern0pt}X\ {\isacharbar}{\kern0pt}\ X\ {\isachardot}{\kern0pt}oclIsTypeOf{\isacharparenleft}{\kern0pt}BrakeComponent{\isacharparenright}{\kern0pt}{\isacharparenright}{\kern0pt}{\isacharparenright}{\kern0pt}{\isachardoublequoteclose}\isadelimproof
\endisadelimproof
\isanewline}%
\SNIP{lemma:BrakeComponent-allInstances-at-pre-oclIsTypeOfBrakeComponent-3}{%
\isadelimproof
\ \ \endisadelimproof
\isatagproof
\isakeywordONE{unfolding}\isamarkupfalse%
\ OclAllInstances{\isacharunderscore}{\kern0pt}at{\isacharunderscore}{\kern0pt}pre{\isacharunderscore}{\kern0pt}def%
\endisatagproof
\isanewline}%
\SNIP{lemma:BrakeComponent-allInstances-at-pre-oclIsTypeOfBrakeComponent-4}{%
\isatagproof
\ \ \isakeywordONE{by}\isamarkupfalse%
{\isacharparenleft}{\kern0pt}rule\ BrakeComponent{\isacharunderscore}{\kern0pt}allInstances{\isacharunderscore}{\kern0pt}generic{\isacharunderscore}{\kern0pt}oclIsTypeOf\isactrlsub B\isactrlsub r\isactrlsub a\isactrlsub k\isactrlsub e\isactrlsub C\isactrlsub o\isactrlsub m\isactrlsub p\isactrlsub o\isactrlsub n\isactrlsub e\isactrlsub n\isactrlsub t{\isacharparenright}{\kern0pt}\endisatagproof
\isadelimproof
\endisadelimproof
}%
\SNIP{lemma:ABSSensor-allInstances-at-pre-oclIsTypeOfABSSensor-0}{%
\setisabellecontext{Brake{\isacharunderscore}{\kern0pt}System}%
\isakeywordONE{lemma}\isamarkupfalse%
\ ABSSensor{\isacharunderscore}{\kern0pt}allInstances{\isacharunderscore}{\kern0pt}at{\isacharunderscore}{\kern0pt}pre{\isacharunderscore}{\kern0pt}oclIsTypeOf\isactrlsub A\isactrlsub B\isactrlsub S\isactrlsub S\isactrlsub e\isactrlsub n\isactrlsub s\isactrlsub o\isactrlsub r{\isacharcolon}{\kern0pt}\isanewline}%
\SNIP{lemma:ABSSensor-allInstances-at-pre-oclIsTypeOfABSSensor-1}{%
\ \ \isakeywordTWO{fixes}\ {\isasymtau}\ {\isacharcolon}{\kern0pt}{\isacharcolon}{\kern0pt}\ {\isachardoublequoteopen}{\isasymAA}\ st{\isachardoublequoteclose}\isanewline}%
\SNIP{lemma:ABSSensor-allInstances-at-pre-oclIsTypeOfABSSensor-2}{%
\ \ \isakeywordTWO{shows}\ {\isachardoublequoteopen}{\isasymtau}\ {\isasymTurnstile}\ {\isacharparenleft}{\kern0pt}ABSSensor\ {\isachardot}{\kern0pt}allInstances{\isacharat}{\kern0pt}pre{\isacharparenleft}{\kern0pt}{\isacharparenright}{\kern0pt}{\isacharminus}{\kern0pt}{\isachargreater}{\kern0pt}forAll\isactrlsub S\isactrlsub e\isactrlsub t{\isacharparenleft}{\kern0pt}X\ {\isacharbar}{\kern0pt}\ X\ {\isachardot}{\kern0pt}oclIsTypeOf{\isacharparenleft}{\kern0pt}ABSSensor{\isacharparenright}{\kern0pt}{\isacharparenright}{\kern0pt}{\isacharparenright}{\kern0pt}{\isachardoublequoteclose}\isadelimproof
\endisadelimproof
\isanewline}%
\SNIP{lemma:ABSSensor-allInstances-at-pre-oclIsTypeOfABSSensor-3}{%
\isadelimproof
\ \ \endisadelimproof
\isatagproof
\isakeywordONE{unfolding}\isamarkupfalse%
\ OclAllInstances{\isacharunderscore}{\kern0pt}at{\isacharunderscore}{\kern0pt}pre{\isacharunderscore}{\kern0pt}def%
\endisatagproof
\isanewline}%
\SNIP{lemma:ABSSensor-allInstances-at-pre-oclIsTypeOfABSSensor-4}{%
\isatagproof
\ \ \isakeywordONE{by}\isamarkupfalse%
{\isacharparenleft}{\kern0pt}rule\ ABSSensor{\isacharunderscore}{\kern0pt}allInstances{\isacharunderscore}{\kern0pt}generic{\isacharunderscore}{\kern0pt}oclIsTypeOf\isactrlsub A\isactrlsub B\isactrlsub S\isactrlsub S\isactrlsub e\isactrlsub n\isactrlsub s\isactrlsub o\isactrlsub r{\isacharparenright}{\kern0pt}\endisatagproof
\isadelimproof
\endisadelimproof
}%
\SNIP{lemma:BrakeCaliper-allInstances-at-pre-oclIsTypeOfBrakeCaliper-0}{%
\setisabellecontext{Brake{\isacharunderscore}{\kern0pt}System}%
\isakeywordONE{lemma}\isamarkupfalse%
\ BrakeCaliper{\isacharunderscore}{\kern0pt}allInstances{\isacharunderscore}{\kern0pt}at{\isacharunderscore}{\kern0pt}pre{\isacharunderscore}{\kern0pt}oclIsTypeOf\isactrlsub B\isactrlsub r\isactrlsub a\isactrlsub k\isactrlsub e\isactrlsub C\isactrlsub a\isactrlsub l\isactrlsub i\isactrlsub p\isactrlsub e\isactrlsub r{\isacharcolon}{\kern0pt}\isanewline}%
\SNIP{lemma:BrakeCaliper-allInstances-at-pre-oclIsTypeOfBrakeCaliper-1}{%
\ \ \isakeywordTWO{fixes}\ {\isasymtau}\ {\isacharcolon}{\kern0pt}{\isacharcolon}{\kern0pt}\ {\isachardoublequoteopen}{\isasymAA}\ st{\isachardoublequoteclose}\isanewline}%
\SNIP{lemma:BrakeCaliper-allInstances-at-pre-oclIsTypeOfBrakeCaliper-2}{%
\ \ \isakeywordTWO{shows}\ {\isachardoublequoteopen}{\isasymtau}\ {\isasymTurnstile}\ {\isacharparenleft}{\kern0pt}BrakeCaliper\ {\isachardot}{\kern0pt}allInstances{\isacharat}{\kern0pt}pre{\isacharparenleft}{\kern0pt}{\isacharparenright}{\kern0pt}{\isacharminus}{\kern0pt}{\isachargreater}{\kern0pt}forAll\isactrlsub S\isactrlsub e\isactrlsub t{\isacharparenleft}{\kern0pt}X\ {\isacharbar}{\kern0pt}\ X\ {\isachardot}{\kern0pt}oclIsTypeOf{\isacharparenleft}{\kern0pt}BrakeCaliper{\isacharparenright}{\kern0pt}{\isacharparenright}{\kern0pt}{\isacharparenright}{\kern0pt}{\isachardoublequoteclose}\isadelimproof
\endisadelimproof
\isanewline}%
\SNIP{lemma:BrakeCaliper-allInstances-at-pre-oclIsTypeOfBrakeCaliper-3}{%
\isadelimproof
\ \ \endisadelimproof
\isatagproof
\isakeywordONE{unfolding}\isamarkupfalse%
\ OclAllInstances{\isacharunderscore}{\kern0pt}at{\isacharunderscore}{\kern0pt}pre{\isacharunderscore}{\kern0pt}def%
\endisatagproof
\isanewline}%
\SNIP{lemma:BrakeCaliper-allInstances-at-pre-oclIsTypeOfBrakeCaliper-4}{%
\isatagproof
\ \ \isakeywordONE{by}\isamarkupfalse%
{\isacharparenleft}{\kern0pt}rule\ BrakeCaliper{\isacharunderscore}{\kern0pt}allInstances{\isacharunderscore}{\kern0pt}generic{\isacharunderscore}{\kern0pt}oclIsTypeOf\isactrlsub B\isactrlsub r\isactrlsub a\isactrlsub k\isactrlsub e\isactrlsub C\isactrlsub a\isactrlsub l\isactrlsub i\isactrlsub p\isactrlsub e\isactrlsub r{\isacharparenright}{\kern0pt}\endisatagproof
\isadelimproof
\endisadelimproof
}%
\SNIP{lemma:BrakeHose-allInstances-at-pre-oclIsTypeOfBrakeHose-0}{%
\setisabellecontext{Brake{\isacharunderscore}{\kern0pt}System}%
\isakeywordONE{lemma}\isamarkupfalse%
\ BrakeHose{\isacharunderscore}{\kern0pt}allInstances{\isacharunderscore}{\kern0pt}at{\isacharunderscore}{\kern0pt}pre{\isacharunderscore}{\kern0pt}oclIsTypeOf\isactrlsub B\isactrlsub r\isactrlsub a\isactrlsub k\isactrlsub e\isactrlsub H\isactrlsub o\isactrlsub s\isactrlsub e{\isacharcolon}{\kern0pt}\isanewline}%
\SNIP{lemma:BrakeHose-allInstances-at-pre-oclIsTypeOfBrakeHose-1}{%
\ \ \isakeywordTWO{fixes}\ {\isasymtau}\ {\isacharcolon}{\kern0pt}{\isacharcolon}{\kern0pt}\ {\isachardoublequoteopen}{\isasymAA}\ st{\isachardoublequoteclose}\isanewline}%
\SNIP{lemma:BrakeHose-allInstances-at-pre-oclIsTypeOfBrakeHose-2}{%
\ \ \isakeywordTWO{shows}\ {\isachardoublequoteopen}{\isasymtau}\ {\isasymTurnstile}\ {\isacharparenleft}{\kern0pt}BrakeHose\ {\isachardot}{\kern0pt}allInstances{\isacharat}{\kern0pt}pre{\isacharparenleft}{\kern0pt}{\isacharparenright}{\kern0pt}{\isacharminus}{\kern0pt}{\isachargreater}{\kern0pt}forAll\isactrlsub S\isactrlsub e\isactrlsub t{\isacharparenleft}{\kern0pt}X\ {\isacharbar}{\kern0pt}\ X\ {\isachardot}{\kern0pt}oclIsTypeOf{\isacharparenleft}{\kern0pt}BrakeHose{\isacharparenright}{\kern0pt}{\isacharparenright}{\kern0pt}{\isacharparenright}{\kern0pt}{\isachardoublequoteclose}\isadelimproof
\endisadelimproof
\isanewline}%
\SNIP{lemma:BrakeHose-allInstances-at-pre-oclIsTypeOfBrakeHose-3}{%
\isadelimproof
\ \ \endisadelimproof
\isatagproof
\isakeywordONE{unfolding}\isamarkupfalse%
\ OclAllInstances{\isacharunderscore}{\kern0pt}at{\isacharunderscore}{\kern0pt}pre{\isacharunderscore}{\kern0pt}def%
\endisatagproof
\isanewline}%
\SNIP{lemma:BrakeHose-allInstances-at-pre-oclIsTypeOfBrakeHose-4}{%
\isatagproof
\ \ \isakeywordONE{by}\isamarkupfalse%
{\isacharparenleft}{\kern0pt}rule\ BrakeHose{\isacharunderscore}{\kern0pt}allInstances{\isacharunderscore}{\kern0pt}generic{\isacharunderscore}{\kern0pt}oclIsTypeOf\isactrlsub B\isactrlsub r\isactrlsub a\isactrlsub k\isactrlsub e\isactrlsub H\isactrlsub o\isactrlsub s\isactrlsub e{\isacharparenright}{\kern0pt}\endisatagproof
\isadelimproof
\endisadelimproof
}%
\SNIP{lemma:BrakeDisk-allInstances-at-pre-oclIsTypeOfBrakeDisk-0}{%
\setisabellecontext{Brake{\isacharunderscore}{\kern0pt}System}%
\isakeywordONE{lemma}\isamarkupfalse%
\ BrakeDisk{\isacharunderscore}{\kern0pt}allInstances{\isacharunderscore}{\kern0pt}at{\isacharunderscore}{\kern0pt}pre{\isacharunderscore}{\kern0pt}oclIsTypeOf\isactrlsub B\isactrlsub r\isactrlsub a\isactrlsub k\isactrlsub e\isactrlsub D\isactrlsub i\isactrlsub s\isactrlsub k{\isacharcolon}{\kern0pt}\isanewline}%
\SNIP{lemma:BrakeDisk-allInstances-at-pre-oclIsTypeOfBrakeDisk-1}{%
\ \ \isakeywordTWO{fixes}\ {\isasymtau}\ {\isacharcolon}{\kern0pt}{\isacharcolon}{\kern0pt}\ {\isachardoublequoteopen}{\isasymAA}\ st{\isachardoublequoteclose}\isanewline}%
\SNIP{lemma:BrakeDisk-allInstances-at-pre-oclIsTypeOfBrakeDisk-2}{%
\ \ \isakeywordTWO{shows}\ {\isachardoublequoteopen}{\isasymtau}\ {\isasymTurnstile}\ {\isacharparenleft}{\kern0pt}BrakeDisk\ {\isachardot}{\kern0pt}allInstances{\isacharat}{\kern0pt}pre{\isacharparenleft}{\kern0pt}{\isacharparenright}{\kern0pt}{\isacharminus}{\kern0pt}{\isachargreater}{\kern0pt}forAll\isactrlsub S\isactrlsub e\isactrlsub t{\isacharparenleft}{\kern0pt}X\ {\isacharbar}{\kern0pt}\ X\ {\isachardot}{\kern0pt}oclIsTypeOf{\isacharparenleft}{\kern0pt}BrakeDisk{\isacharparenright}{\kern0pt}{\isacharparenright}{\kern0pt}{\isacharparenright}{\kern0pt}{\isachardoublequoteclose}\isadelimproof
\endisadelimproof
\isanewline}%
\SNIP{lemma:BrakeDisk-allInstances-at-pre-oclIsTypeOfBrakeDisk-3}{%
\isadelimproof
\ \ \endisadelimproof
\isatagproof
\isakeywordONE{unfolding}\isamarkupfalse%
\ OclAllInstances{\isacharunderscore}{\kern0pt}at{\isacharunderscore}{\kern0pt}pre{\isacharunderscore}{\kern0pt}def%
\endisatagproof
\isanewline}%
\SNIP{lemma:BrakeDisk-allInstances-at-pre-oclIsTypeOfBrakeDisk-4}{%
\isatagproof
\ \ \isakeywordONE{by}\isamarkupfalse%
{\isacharparenleft}{\kern0pt}rule\ BrakeDisk{\isacharunderscore}{\kern0pt}allInstances{\isacharunderscore}{\kern0pt}generic{\isacharunderscore}{\kern0pt}oclIsTypeOf\isactrlsub B\isactrlsub r\isactrlsub a\isactrlsub k\isactrlsub e\isactrlsub D\isactrlsub i\isactrlsub s\isactrlsub k{\isacharparenright}{\kern0pt}\endisatagproof
\isadelimproof
\endisadelimproof
}%
\SNIP{lemma:BrakePad-allInstances-at-pre-oclIsTypeOfBrakePad-0}{%
\setisabellecontext{Brake{\isacharunderscore}{\kern0pt}System}%
\isakeywordONE{lemma}\isamarkupfalse%
\ BrakePad{\isacharunderscore}{\kern0pt}allInstances{\isacharunderscore}{\kern0pt}at{\isacharunderscore}{\kern0pt}pre{\isacharunderscore}{\kern0pt}oclIsTypeOf\isactrlsub B\isactrlsub r\isactrlsub a\isactrlsub k\isactrlsub e\isactrlsub P\isactrlsub a\isactrlsub d{\isacharcolon}{\kern0pt}\isanewline}%
\SNIP{lemma:BrakePad-allInstances-at-pre-oclIsTypeOfBrakePad-1}{%
\ \ \isakeywordTWO{fixes}\ {\isasymtau}\ {\isacharcolon}{\kern0pt}{\isacharcolon}{\kern0pt}\ {\isachardoublequoteopen}{\isasymAA}\ st{\isachardoublequoteclose}\isanewline}%
\SNIP{lemma:BrakePad-allInstances-at-pre-oclIsTypeOfBrakePad-2}{%
\ \ \isakeywordTWO{shows}\ {\isachardoublequoteopen}{\isasymtau}\ {\isasymTurnstile}\ {\isacharparenleft}{\kern0pt}BrakePad\ {\isachardot}{\kern0pt}allInstances{\isacharat}{\kern0pt}pre{\isacharparenleft}{\kern0pt}{\isacharparenright}{\kern0pt}{\isacharminus}{\kern0pt}{\isachargreater}{\kern0pt}forAll\isactrlsub S\isactrlsub e\isactrlsub t{\isacharparenleft}{\kern0pt}X\ {\isacharbar}{\kern0pt}\ X\ {\isachardot}{\kern0pt}oclIsTypeOf{\isacharparenleft}{\kern0pt}BrakePad{\isacharparenright}{\kern0pt}{\isacharparenright}{\kern0pt}{\isacharparenright}{\kern0pt}{\isachardoublequoteclose}\isadelimproof
\endisadelimproof
\isanewline}%
\SNIP{lemma:BrakePad-allInstances-at-pre-oclIsTypeOfBrakePad-3}{%
\isadelimproof
\ \ \endisadelimproof
\isatagproof
\isakeywordONE{unfolding}\isamarkupfalse%
\ OclAllInstances{\isacharunderscore}{\kern0pt}at{\isacharunderscore}{\kern0pt}pre{\isacharunderscore}{\kern0pt}def%
\endisatagproof
\isanewline}%
\SNIP{lemma:BrakePad-allInstances-at-pre-oclIsTypeOfBrakePad-4}{%
\isatagproof
\ \ \isakeywordONE{by}\isamarkupfalse%
{\isacharparenleft}{\kern0pt}rule\ BrakePad{\isacharunderscore}{\kern0pt}allInstances{\isacharunderscore}{\kern0pt}generic{\isacharunderscore}{\kern0pt}oclIsTypeOf\isactrlsub B\isactrlsub r\isactrlsub a\isactrlsub k\isactrlsub e\isactrlsub P\isactrlsub a\isactrlsub d{\isacharparenright}{\kern0pt}\endisatagproof
\isadelimproof
\endisadelimproof
}%
\SNIP{lemma:CAD-Model-allInstances-at-pre-oclIsTypeOfCAD-Model-0}{%
\setisabellecontext{Brake{\isacharunderscore}{\kern0pt}System}%
\isakeywordONE{lemma}\isamarkupfalse%
\ CAD{\isacharunderscore}{\kern0pt}Model{\isacharunderscore}{\kern0pt}allInstances{\isacharunderscore}{\kern0pt}at{\isacharunderscore}{\kern0pt}pre{\isacharunderscore}{\kern0pt}oclIsTypeOf\isactrlsub C\isactrlsub A\isactrlsub D\isactrlsub {\isacharunderscore}{\kern0pt}\isactrlsub M\isactrlsub o\isactrlsub d\isactrlsub e\isactrlsub l{\isacharcolon}{\kern0pt}\isanewline}%
\SNIP{lemma:CAD-Model-allInstances-at-pre-oclIsTypeOfCAD-Model-1}{%
\ \ \isakeywordTWO{fixes}\ {\isasymtau}\ {\isacharcolon}{\kern0pt}{\isacharcolon}{\kern0pt}\ {\isachardoublequoteopen}{\isasymAA}\ st{\isachardoublequoteclose}\isanewline}%
\SNIP{lemma:CAD-Model-allInstances-at-pre-oclIsTypeOfCAD-Model-2}{%
\ \ \isakeywordTWO{shows}\ {\isachardoublequoteopen}{\isasymtau}\ {\isasymTurnstile}\ {\isacharparenleft}{\kern0pt}CAD{\isacharunderscore}{\kern0pt}Model\ {\isachardot}{\kern0pt}allInstances{\isacharat}{\kern0pt}pre{\isacharparenleft}{\kern0pt}{\isacharparenright}{\kern0pt}{\isacharminus}{\kern0pt}{\isachargreater}{\kern0pt}forAll\isactrlsub S\isactrlsub e\isactrlsub t{\isacharparenleft}{\kern0pt}X\ {\isacharbar}{\kern0pt}\ X\ {\isachardot}{\kern0pt}oclIsTypeOf{\isacharparenleft}{\kern0pt}CAD{\isacharunderscore}{\kern0pt}Model{\isacharparenright}{\kern0pt}{\isacharparenright}{\kern0pt}{\isacharparenright}{\kern0pt}{\isachardoublequoteclose}\isadelimproof
\endisadelimproof
\isanewline}%
\SNIP{lemma:CAD-Model-allInstances-at-pre-oclIsTypeOfCAD-Model-3}{%
\isadelimproof
\ \ \endisadelimproof
\isatagproof
\isakeywordONE{unfolding}\isamarkupfalse%
\ OclAllInstances{\isacharunderscore}{\kern0pt}at{\isacharunderscore}{\kern0pt}pre{\isacharunderscore}{\kern0pt}def%
\endisatagproof
\isanewline}%
\SNIP{lemma:CAD-Model-allInstances-at-pre-oclIsTypeOfCAD-Model-4}{%
\isatagproof
\ \ \isakeywordONE{by}\isamarkupfalse%
{\isacharparenleft}{\kern0pt}rule\ CAD{\isacharunderscore}{\kern0pt}Model{\isacharunderscore}{\kern0pt}allInstances{\isacharunderscore}{\kern0pt}generic{\isacharunderscore}{\kern0pt}oclIsTypeOf\isactrlsub C\isactrlsub A\isactrlsub D\isactrlsub {\isacharunderscore}{\kern0pt}\isactrlsub M\isactrlsub o\isactrlsub d\isactrlsub e\isactrlsub l{\isacharparenright}{\kern0pt}\endisatagproof
\isadelimproof
\endisadelimproof
}%
\SNIP{lemma:Namespace-allInstances-at-pre-oclIsTypeOfNamespace-0}{%
\setisabellecontext{Brake{\isacharunderscore}{\kern0pt}System}%
\isakeywordONE{lemma}\isamarkupfalse%
\ Namespace{\isacharunderscore}{\kern0pt}allInstances{\isacharunderscore}{\kern0pt}at{\isacharunderscore}{\kern0pt}pre{\isacharunderscore}{\kern0pt}oclIsTypeOf\isactrlsub N\isactrlsub a\isactrlsub m\isactrlsub e\isactrlsub s\isactrlsub p\isactrlsub a\isactrlsub c\isactrlsub e{\isacharcolon}{\kern0pt}\isanewline}%
\SNIP{lemma:Namespace-allInstances-at-pre-oclIsTypeOfNamespace-1}{%
\ \ \isakeywordTWO{fixes}\ {\isasymtau}\ {\isacharcolon}{\kern0pt}{\isacharcolon}{\kern0pt}\ {\isachardoublequoteopen}{\isasymAA}\ st{\isachardoublequoteclose}\isanewline}%
\SNIP{lemma:Namespace-allInstances-at-pre-oclIsTypeOfNamespace-2}{%
\ \ \isakeywordTWO{shows}\ {\isachardoublequoteopen}{\isasymtau}\ {\isasymTurnstile}\ {\isacharparenleft}{\kern0pt}Namespace\ {\isachardot}{\kern0pt}allInstances{\isacharat}{\kern0pt}pre{\isacharparenleft}{\kern0pt}{\isacharparenright}{\kern0pt}{\isacharminus}{\kern0pt}{\isachargreater}{\kern0pt}forAll\isactrlsub S\isactrlsub e\isactrlsub t{\isacharparenleft}{\kern0pt}X\ {\isacharbar}{\kern0pt}\ X\ {\isachardot}{\kern0pt}oclIsTypeOf{\isacharparenleft}{\kern0pt}Namespace{\isacharparenright}{\kern0pt}{\isacharparenright}{\kern0pt}{\isacharparenright}{\kern0pt}{\isachardoublequoteclose}\isadelimproof
\endisadelimproof
\isanewline}%
\SNIP{lemma:Namespace-allInstances-at-pre-oclIsTypeOfNamespace-3}{%
\isadelimproof
\ \ \endisadelimproof
\isatagproof
\isakeywordONE{unfolding}\isamarkupfalse%
\ OclAllInstances{\isacharunderscore}{\kern0pt}at{\isacharunderscore}{\kern0pt}pre{\isacharunderscore}{\kern0pt}def%
\endisatagproof
\isanewline}%
\SNIP{lemma:Namespace-allInstances-at-pre-oclIsTypeOfNamespace-4}{%
\isatagproof
\ \ \isakeywordONE{by}\isamarkupfalse%
{\isacharparenleft}{\kern0pt}rule\ Namespace{\isacharunderscore}{\kern0pt}allInstances{\isacharunderscore}{\kern0pt}generic{\isacharunderscore}{\kern0pt}oclIsTypeOf\isactrlsub N\isactrlsub a\isactrlsub m\isactrlsub e\isactrlsub s\isactrlsub p\isactrlsub a\isactrlsub c\isactrlsub e{\isacharparenright}{\kern0pt}\endisatagproof
\isadelimproof
\endisadelimproof
}%
\SNIP{lemma:Parameter-allInstances-at-pre-oclIsTypeOfParameter-0}{%
\setisabellecontext{Brake{\isacharunderscore}{\kern0pt}System}%
\isakeywordONE{lemma}\isamarkupfalse%
\ Parameter{\isacharunderscore}{\kern0pt}allInstances{\isacharunderscore}{\kern0pt}at{\isacharunderscore}{\kern0pt}pre{\isacharunderscore}{\kern0pt}oclIsTypeOf\isactrlsub P\isactrlsub a\isactrlsub r\isactrlsub a\isactrlsub m\isactrlsub e\isactrlsub t\isactrlsub e\isactrlsub r{\isacharcolon}{\kern0pt}\isanewline}%
\SNIP{lemma:Parameter-allInstances-at-pre-oclIsTypeOfParameter-1}{%
\ \ \isakeywordTWO{fixes}\ {\isasymtau}\ {\isacharcolon}{\kern0pt}{\isacharcolon}{\kern0pt}\ {\isachardoublequoteopen}{\isasymAA}\ st{\isachardoublequoteclose}\isanewline}%
\SNIP{lemma:Parameter-allInstances-at-pre-oclIsTypeOfParameter-2}{%
\ \ \isakeywordTWO{shows}\ {\isachardoublequoteopen}{\isasymtau}\ {\isasymTurnstile}\ {\isacharparenleft}{\kern0pt}Parameter\ {\isachardot}{\kern0pt}allInstances{\isacharat}{\kern0pt}pre{\isacharparenleft}{\kern0pt}{\isacharparenright}{\kern0pt}{\isacharminus}{\kern0pt}{\isachargreater}{\kern0pt}forAll\isactrlsub S\isactrlsub e\isactrlsub t{\isacharparenleft}{\kern0pt}X\ {\isacharbar}{\kern0pt}\ X\ {\isachardot}{\kern0pt}oclIsTypeOf{\isacharparenleft}{\kern0pt}Parameter{\isacharparenright}{\kern0pt}{\isacharparenright}{\kern0pt}{\isacharparenright}{\kern0pt}{\isachardoublequoteclose}\isadelimproof
\endisadelimproof
\isanewline}%
\SNIP{lemma:Parameter-allInstances-at-pre-oclIsTypeOfParameter-3}{%
\isadelimproof
\ \ \endisadelimproof
\isatagproof
\isakeywordONE{unfolding}\isamarkupfalse%
\ OclAllInstances{\isacharunderscore}{\kern0pt}at{\isacharunderscore}{\kern0pt}pre{\isacharunderscore}{\kern0pt}def%
\endisatagproof
\isanewline}%
\SNIP{lemma:Parameter-allInstances-at-pre-oclIsTypeOfParameter-4}{%
\isatagproof
\ \ \isakeywordONE{by}\isamarkupfalse%
{\isacharparenleft}{\kern0pt}rule\ Parameter{\isacharunderscore}{\kern0pt}allInstances{\isacharunderscore}{\kern0pt}generic{\isacharunderscore}{\kern0pt}oclIsTypeOf\isactrlsub P\isactrlsub a\isactrlsub r\isactrlsub a\isactrlsub m\isactrlsub e\isactrlsub t\isactrlsub e\isactrlsub r{\isacharparenright}{\kern0pt}\endisatagproof
\isadelimproof
\endisadelimproof
}%
\SNIP{lemma:NumericParameter-allInstances-at-pre-oclIsTypeOfNumericParameter-0}{%
\setisabellecontext{Brake{\isacharunderscore}{\kern0pt}System}%
\isakeywordONE{lemma}\isamarkupfalse%
\ NumericParameter{\isacharunderscore}{\kern0pt}allInstances{\isacharunderscore}{\kern0pt}at{\isacharunderscore}{\kern0pt}pre{\isacharunderscore}{\kern0pt}oclIsTypeOf\isactrlsub N\isactrlsub u\isactrlsub m\isactrlsub e\isactrlsub r\isactrlsub i\isactrlsub c\isactrlsub P\isactrlsub a\isactrlsub r\isactrlsub a\isactrlsub m\isactrlsub e\isactrlsub t\isactrlsub e\isactrlsub r{\isacharcolon}{\kern0pt}\isanewline}%
\SNIP{lemma:NumericParameter-allInstances-at-pre-oclIsTypeOfNumericParameter-1}{%
\ \ \isakeywordTWO{fixes}\ {\isasymtau}\ {\isacharcolon}{\kern0pt}{\isacharcolon}{\kern0pt}\ {\isachardoublequoteopen}{\isasymAA}\ st{\isachardoublequoteclose}\isanewline}%
\SNIP{lemma:NumericParameter-allInstances-at-pre-oclIsTypeOfNumericParameter-2}{%
\ \ \isakeywordTWO{shows}\ {\isachardoublequoteopen}{\isasymtau}\ {\isasymTurnstile}\isanewline}%
\SNIP{lemma:NumericParameter-allInstances-at-pre-oclIsTypeOfNumericParameter-3}{%
\ \ \ \ {\isacharparenleft}{\kern0pt}NumericParameter\ {\isachardot}{\kern0pt}allInstances{\isacharat}{\kern0pt}pre{\isacharparenleft}{\kern0pt}{\isacharparenright}{\kern0pt}{\isacharminus}{\kern0pt}{\isachargreater}{\kern0pt}forAll\isactrlsub S\isactrlsub e\isactrlsub t{\isacharparenleft}{\kern0pt}X\ {\isacharbar}{\kern0pt}\ X\ {\isachardot}{\kern0pt}oclIsTypeOf{\isacharparenleft}{\kern0pt}NumericParameter{\isacharparenright}{\kern0pt}{\isacharparenright}{\kern0pt}{\isacharparenright}{\kern0pt}{\isachardoublequoteclose}\isadelimproof
\endisadelimproof
\isanewline}%
\SNIP{lemma:NumericParameter-allInstances-at-pre-oclIsTypeOfNumericParameter-4}{%
\isadelimproof
\ \ \endisadelimproof
\isatagproof
\isakeywordONE{unfolding}\isamarkupfalse%
\ OclAllInstances{\isacharunderscore}{\kern0pt}at{\isacharunderscore}{\kern0pt}pre{\isacharunderscore}{\kern0pt}def%
\endisatagproof
\isanewline}%
\SNIP{lemma:NumericParameter-allInstances-at-pre-oclIsTypeOfNumericParameter-5}{%
\isatagproof
\ \ \isakeywordONE{by}\isamarkupfalse%
{\isacharparenleft}{\kern0pt}rule\ NumericParameter{\isacharunderscore}{\kern0pt}allInstances{\isacharunderscore}{\kern0pt}generic{\isacharunderscore}{\kern0pt}oclIsTypeOf\isactrlsub N\isactrlsub u\isactrlsub m\isactrlsub e\isactrlsub r\isactrlsub i\isactrlsub c\isactrlsub P\isactrlsub a\isactrlsub r\isactrlsub a\isactrlsub m\isactrlsub e\isactrlsub t\isactrlsub e\isactrlsub r{\isacharparenright}{\kern0pt}\endisatagproof
\isadelimproof
\endisadelimproof
}%
\SNIP{lemma:StringParameter-allInstances-at-pre-oclIsTypeOfStringParameter-0}{%
\setisabellecontext{Brake{\isacharunderscore}{\kern0pt}System}%
\isakeywordONE{lemma}\isamarkupfalse%
\ StringParameter{\isacharunderscore}{\kern0pt}allInstances{\isacharunderscore}{\kern0pt}at{\isacharunderscore}{\kern0pt}pre{\isacharunderscore}{\kern0pt}oclIsTypeOf\isactrlsub S\isactrlsub t\isactrlsub r\isactrlsub i\isactrlsub n\isactrlsub g\isactrlsub P\isactrlsub a\isactrlsub r\isactrlsub a\isactrlsub m\isactrlsub e\isactrlsub t\isactrlsub e\isactrlsub r{\isacharcolon}{\kern0pt}\isanewline}%
\SNIP{lemma:StringParameter-allInstances-at-pre-oclIsTypeOfStringParameter-1}{%
\ \ \isakeywordTWO{fixes}\ {\isasymtau}\ {\isacharcolon}{\kern0pt}{\isacharcolon}{\kern0pt}\ {\isachardoublequoteopen}{\isasymAA}\ st{\isachardoublequoteclose}\isanewline}%
\SNIP{lemma:StringParameter-allInstances-at-pre-oclIsTypeOfStringParameter-2}{%
\ \ \isakeywordTWO{shows}\ {\isachardoublequoteopen}{\isasymtau}\ {\isasymTurnstile}\isanewline}%
\SNIP{lemma:StringParameter-allInstances-at-pre-oclIsTypeOfStringParameter-3}{%
\ \ \ \ {\isacharparenleft}{\kern0pt}StringParameter\ {\isachardot}{\kern0pt}allInstances{\isacharat}{\kern0pt}pre{\isacharparenleft}{\kern0pt}{\isacharparenright}{\kern0pt}{\isacharminus}{\kern0pt}{\isachargreater}{\kern0pt}forAll\isactrlsub S\isactrlsub e\isactrlsub t{\isacharparenleft}{\kern0pt}X\ {\isacharbar}{\kern0pt}\ X\ {\isachardot}{\kern0pt}oclIsTypeOf{\isacharparenleft}{\kern0pt}StringParameter{\isacharparenright}{\kern0pt}{\isacharparenright}{\kern0pt}{\isacharparenright}{\kern0pt}{\isachardoublequoteclose}\isadelimproof
\endisadelimproof
\isanewline}%
\SNIP{lemma:StringParameter-allInstances-at-pre-oclIsTypeOfStringParameter-4}{%
\isadelimproof
\ \ \endisadelimproof
\isatagproof
\isakeywordONE{unfolding}\isamarkupfalse%
\ OclAllInstances{\isacharunderscore}{\kern0pt}at{\isacharunderscore}{\kern0pt}pre{\isacharunderscore}{\kern0pt}def%
\endisatagproof
\isanewline}%
\SNIP{lemma:StringParameter-allInstances-at-pre-oclIsTypeOfStringParameter-5}{%
\isatagproof
\ \ \isakeywordONE{by}\isamarkupfalse%
{\isacharparenleft}{\kern0pt}rule\ StringParameter{\isacharunderscore}{\kern0pt}allInstances{\isacharunderscore}{\kern0pt}generic{\isacharunderscore}{\kern0pt}oclIsTypeOf\isactrlsub S\isactrlsub t\isactrlsub r\isactrlsub i\isactrlsub n\isactrlsub g\isactrlsub P\isactrlsub a\isactrlsub r\isactrlsub a\isactrlsub m\isactrlsub e\isactrlsub t\isactrlsub e\isactrlsub r{\isacharparenright}{\kern0pt}\endisatagproof
\isadelimproof
\endisadelimproof
}%
\SNIP{lemma:BooleanParameter-allInstances-at-pre-oclIsTypeOfBooleanParameter-0}{%
\setisabellecontext{Brake{\isacharunderscore}{\kern0pt}System}%
\isakeywordONE{lemma}\isamarkupfalse%
\ BooleanParameter{\isacharunderscore}{\kern0pt}allInstances{\isacharunderscore}{\kern0pt}at{\isacharunderscore}{\kern0pt}pre{\isacharunderscore}{\kern0pt}oclIsTypeOf\isactrlsub B\isactrlsub o\isactrlsub o\isactrlsub l\isactrlsub e\isactrlsub a\isactrlsub n\isactrlsub P\isactrlsub a\isactrlsub r\isactrlsub a\isactrlsub m\isactrlsub e\isactrlsub t\isactrlsub e\isactrlsub r{\isacharcolon}{\kern0pt}\isanewline}%
\SNIP{lemma:BooleanParameter-allInstances-at-pre-oclIsTypeOfBooleanParameter-1}{%
\ \ \isakeywordTWO{fixes}\ {\isasymtau}\ {\isacharcolon}{\kern0pt}{\isacharcolon}{\kern0pt}\ {\isachardoublequoteopen}{\isasymAA}\ st{\isachardoublequoteclose}\isanewline}%
\SNIP{lemma:BooleanParameter-allInstances-at-pre-oclIsTypeOfBooleanParameter-2}{%
\ \ \isakeywordTWO{shows}\ {\isachardoublequoteopen}{\isasymtau}\ {\isasymTurnstile}\isanewline}%
\SNIP{lemma:BooleanParameter-allInstances-at-pre-oclIsTypeOfBooleanParameter-3}{%
\ \ \ \ {\isacharparenleft}{\kern0pt}BooleanParameter\ {\isachardot}{\kern0pt}allInstances{\isacharat}{\kern0pt}pre{\isacharparenleft}{\kern0pt}{\isacharparenright}{\kern0pt}{\isacharminus}{\kern0pt}{\isachargreater}{\kern0pt}forAll\isactrlsub S\isactrlsub e\isactrlsub t{\isacharparenleft}{\kern0pt}X\ {\isacharbar}{\kern0pt}\ X\ {\isachardot}{\kern0pt}oclIsTypeOf{\isacharparenleft}{\kern0pt}BooleanParameter{\isacharparenright}{\kern0pt}{\isacharparenright}{\kern0pt}{\isacharparenright}{\kern0pt}{\isachardoublequoteclose}\isadelimproof
\endisadelimproof
\isanewline}%
\SNIP{lemma:BooleanParameter-allInstances-at-pre-oclIsTypeOfBooleanParameter-4}{%
\isadelimproof
\ \ \endisadelimproof
\isatagproof
\isakeywordONE{unfolding}\isamarkupfalse%
\ OclAllInstances{\isacharunderscore}{\kern0pt}at{\isacharunderscore}{\kern0pt}pre{\isacharunderscore}{\kern0pt}def%
\endisatagproof
\isanewline}%
\SNIP{lemma:BooleanParameter-allInstances-at-pre-oclIsTypeOfBooleanParameter-5}{%
\isatagproof
\ \ \isakeywordONE{by}\isamarkupfalse%
{\isacharparenleft}{\kern0pt}rule\ BooleanParameter{\isacharunderscore}{\kern0pt}allInstances{\isacharunderscore}{\kern0pt}generic{\isacharunderscore}{\kern0pt}oclIsTypeOf\isactrlsub B\isactrlsub o\isactrlsub o\isactrlsub l\isactrlsub e\isactrlsub a\isactrlsub n\isactrlsub P\isactrlsub a\isactrlsub r\isactrlsub a\isactrlsub m\isactrlsub e\isactrlsub t\isactrlsub e\isactrlsub r{\isacharparenright}{\kern0pt}\endisatagproof
\isadelimproof
\endisadelimproof
}%
\SNIP{subsubsection:5f5502-0}{%
\setisabellecontext{Brake{\isacharunderscore}{\kern0pt}System}%
\isadelimdocument
\endisadelimdocument
\isatagdocument
OclIsKindOf Lemmas\isamarkuptrue%
\endisatagdocument
\isadelimdocument
\endisadelimdocument
}%
\SNIP{lemma:BrakeSystem-allInstances-generic-oclIsKindOfBrakeSystem-0}{%
\setisabellecontext{Brake{\isacharunderscore}{\kern0pt}System}%
\isakeywordONE{lemma}\isamarkupfalse%
\ BrakeSystem{\isacharunderscore}{\kern0pt}allInstances{\isacharunderscore}{\kern0pt}generic{\isacharunderscore}{\kern0pt}oclIsKindOf\isactrlsub B\isactrlsub r\isactrlsub a\isactrlsub k\isactrlsub e\isactrlsub S\isactrlsub y\isactrlsub s\isactrlsub t\isactrlsub e\isactrlsub m{\isacharcolon}{\kern0pt}\isanewline}%
\SNIP{lemma:BrakeSystem-allInstances-generic-oclIsKindOfBrakeSystem-1}{%
\ \ \isakeywordTWO{fixes}\isanewline}%
\SNIP{lemma:BrakeSystem-allInstances-generic-oclIsKindOfBrakeSystem-2}{%
\ \ \ \ {\isasymtau}\ {\isacharcolon}{\kern0pt}{\isacharcolon}{\kern0pt}\ {\isachardoublequoteopen}{\isasymAA}\ st{\isachardoublequoteclose}\ \isakeywordTWO{and}\isanewline}%
\SNIP{lemma:BrakeSystem-allInstances-generic-oclIsKindOfBrakeSystem-3}{%
\ \ \ \ pre{\isacharunderscore}{\kern0pt}post\ {\isacharcolon}{\kern0pt}{\isacharcolon}{\kern0pt}\ {\isachardoublequoteopen}{\isacharparenleft}{\kern0pt}{\isasymAA}{\isacharcomma}{\kern0pt}\ {\isasymAA}\ state{\isacharparenright}{\kern0pt}\ val{\isachardoublequoteclose}\isanewline}%
\SNIP{lemma:BrakeSystem-allInstances-generic-oclIsKindOfBrakeSystem-4}{%
\ \ \isakeywordTWO{shows}\ {\isachardoublequoteopen}{\isasymtau}\ {\isasymTurnstile}\isanewline}%
\SNIP{lemma:BrakeSystem-allInstances-generic-oclIsKindOfBrakeSystem-5}{%
\ \ \ \ {\isacharparenleft}{\kern0pt}{\isacharparenleft}{\kern0pt}OclAllInstances{\isacharunderscore}{\kern0pt}generic\ pre{\isacharunderscore}{\kern0pt}post\ BrakeSystem{\isacharparenright}{\kern0pt}{\isacharminus}{\kern0pt}{\isachargreater}{\kern0pt}forAll\isactrlsub S\isactrlsub e\isactrlsub t{\isacharparenleft}{\kern0pt}X\ {\isacharbar}{\kern0pt}\ X\ {\isachardot}{\kern0pt}oclIsKindOf{\isacharparenleft}{\kern0pt}BrakeSystem{\isacharparenright}{\kern0pt}{\isacharparenright}{\kern0pt}{\isacharparenright}{\kern0pt}{\isachardoublequoteclose}\isadelimproof
\endisadelimproof
\isanewline}%
\SNIP{lemma:BrakeSystem-allInstances-generic-oclIsKindOfBrakeSystem-6}{%
\isadelimproof
\ \ \endisadelimproof
\isatagproof
\isakeywordONE{unfolding}\isamarkupfalse%
\ OclAllInstances{\isacharunderscore}{\kern0pt}generic{\isacharunderscore}{\kern0pt}defined{\isacharbrackleft}{\kern0pt}simplified\ OclValid{\isacharunderscore}{\kern0pt}def{\isacharbrackright}{\kern0pt}\ UML{\isacharunderscore}{\kern0pt}Set{\isachardot}{\kern0pt}OclForall{\isacharunderscore}{\kern0pt}def%
\endisatagproof
\isanewline}%
\SNIP{lemma:BrakeSystem-allInstances-generic-oclIsKindOfBrakeSystem-7}{%
\isatagproof
\ \ \isakeywordONE{unfolding}\isamarkupfalse%
\ OclValid{\isacharunderscore}{\kern0pt}def\ OclAllInstances{\isacharunderscore}{\kern0pt}generic{\isacharunderscore}{\kern0pt}def\ OclIsKindOf\isactrlsub B\isactrlsub r\isactrlsub a\isactrlsub k\isactrlsub e\isactrlsub S\isactrlsub y\isactrlsub s\isactrlsub t\isactrlsub e\isactrlsub m{\isacharunderscore}{\kern0pt}BrakeSystem%
\endisatagproof
\isanewline}%
\SNIP{lemma:BrakeSystem-allInstances-generic-oclIsKindOfBrakeSystem-8}{%
\isatagproof
\ \ \isakeywordONE{apply}\isamarkupfalse%
{\isacharparenleft}{\kern0pt}subst\ {\isacharparenleft}{\kern0pt}{\isadigit{1}}\ {\isadigit{2}}\ {\isadigit{3}}{\isacharparenright}{\kern0pt}\ Abs{\isacharunderscore}{\kern0pt}Set\isactrlsub b\isactrlsub a\isactrlsub s\isactrlsub e{\isacharunderscore}{\kern0pt}inverse{\isacharparenright}{\kern0pt}%
\endisatagproof
\isanewline}%
\SNIP{lemma:BrakeSystem-allInstances-generic-oclIsKindOfBrakeSystem-9}{%
\isatagproof
\ \ \isakeywordONE{unfolding}\isamarkupfalse%
\ bot{\isacharunderscore}{\kern0pt}option{\isacharunderscore}{\kern0pt}def%
\endisatagproof
\isanewline}%
\SNIP{lemma:BrakeSystem-allInstances-generic-oclIsKindOfBrakeSystem-10}{%
\isatagproof
\ \ \isakeywordONE{by}\isamarkupfalse%
\ simp{\isacharunderscore}{\kern0pt}all\endisatagproof
\isadelimproof
\endisadelimproof
}%
\SNIP{lemma:BrakeComponent-allInstances-generic-oclIsKindOfBrakeComponent-0}{%
\setisabellecontext{Brake{\isacharunderscore}{\kern0pt}System}%
\isakeywordONE{lemma}\isamarkupfalse%
\ BrakeComponent{\isacharunderscore}{\kern0pt}allInstances{\isacharunderscore}{\kern0pt}generic{\isacharunderscore}{\kern0pt}oclIsKindOf\isactrlsub B\isactrlsub r\isactrlsub a\isactrlsub k\isactrlsub e\isactrlsub C\isactrlsub o\isactrlsub m\isactrlsub p\isactrlsub o\isactrlsub n\isactrlsub e\isactrlsub n\isactrlsub t{\isacharcolon}{\kern0pt}\isanewline}%
\SNIP{lemma:BrakeComponent-allInstances-generic-oclIsKindOfBrakeComponent-1}{%
\ \ \isakeywordTWO{fixes}\isanewline}%
\SNIP{lemma:BrakeComponent-allInstances-generic-oclIsKindOfBrakeComponent-2}{%
\ \ \ \ {\isasymtau}\ {\isacharcolon}{\kern0pt}{\isacharcolon}{\kern0pt}\ {\isachardoublequoteopen}{\isasymAA}\ st{\isachardoublequoteclose}\ \isakeywordTWO{and}\isanewline}%
\SNIP{lemma:BrakeComponent-allInstances-generic-oclIsKindOfBrakeComponent-3}{%
\ \ \ \ pre{\isacharunderscore}{\kern0pt}post\ {\isacharcolon}{\kern0pt}{\isacharcolon}{\kern0pt}\ {\isachardoublequoteopen}{\isacharparenleft}{\kern0pt}{\isasymAA}{\isacharcomma}{\kern0pt}\ {\isasymAA}\ state{\isacharparenright}{\kern0pt}\ val{\isachardoublequoteclose}\isanewline}%
\SNIP{lemma:BrakeComponent-allInstances-generic-oclIsKindOfBrakeComponent-4}{%
\ \ \isakeywordTWO{shows}\ {\isachardoublequoteopen}{\isasymtau}\ {\isasymTurnstile}\ {\isacharparenleft}{\kern0pt}{\isacharparenleft}{\kern0pt}OclAllInstances{\isacharunderscore}{\kern0pt}generic\ pre{\isacharunderscore}{\kern0pt}post\ BrakeComponent{\isacharparenright}{\kern0pt}\isanewline}%
\SNIP{lemma:BrakeComponent-allInstances-generic-oclIsKindOfBrakeComponent-5}{%
\ \ \ \ \ \ \ \ \ \ \ \ \ \ \ \ \ \ {\isacharminus}{\kern0pt}{\isachargreater}{\kern0pt}forAll\isactrlsub S\isactrlsub e\isactrlsub t{\isacharparenleft}{\kern0pt}X\ {\isacharbar}{\kern0pt}\ X\ {\isachardot}{\kern0pt}oclIsKindOf{\isacharparenleft}{\kern0pt}BrakeComponent{\isacharparenright}{\kern0pt}{\isacharparenright}{\kern0pt}{\isacharparenright}{\kern0pt}{\isachardoublequoteclose}\isadelimproof
\endisadelimproof
\isanewline}%
\SNIP{lemma:BrakeComponent-allInstances-generic-oclIsKindOfBrakeComponent-6}{%
\isadelimproof
\ \ \endisadelimproof
\isatagproof
\isakeywordONE{unfolding}\isamarkupfalse%
\ OclAllInstances{\isacharunderscore}{\kern0pt}generic{\isacharunderscore}{\kern0pt}defined{\isacharbrackleft}{\kern0pt}simplified\ OclValid{\isacharunderscore}{\kern0pt}def{\isacharbrackright}{\kern0pt}\ UML{\isacharunderscore}{\kern0pt}Set{\isachardot}{\kern0pt}OclForall{\isacharunderscore}{\kern0pt}def%
\endisatagproof
\isanewline}%
\SNIP{lemma:BrakeComponent-allInstances-generic-oclIsKindOfBrakeComponent-7}{%
\isatagproof
\ \ \isakeywordONE{unfolding}\isamarkupfalse%
\ OclValid{\isacharunderscore}{\kern0pt}def\ OclAllInstances{\isacharunderscore}{\kern0pt}generic{\isacharunderscore}{\kern0pt}def\ OclIsKindOf\isactrlsub B\isactrlsub r\isactrlsub a\isactrlsub k\isactrlsub e\isactrlsub C\isactrlsub o\isactrlsub m\isactrlsub p\isactrlsub o\isactrlsub n\isactrlsub e\isactrlsub n\isactrlsub t{\isacharunderscore}{\kern0pt}BrakeComponent%
\endisatagproof
\isanewline}%
\SNIP{lemma:BrakeComponent-allInstances-generic-oclIsKindOfBrakeComponent-8}{%
\isatagproof
\ \ \isakeywordONE{apply}\isamarkupfalse%
{\isacharparenleft}{\kern0pt}subst\ {\isacharparenleft}{\kern0pt}{\isadigit{1}}\ {\isadigit{2}}\ {\isadigit{3}}{\isacharparenright}{\kern0pt}\ Abs{\isacharunderscore}{\kern0pt}Set\isactrlsub b\isactrlsub a\isactrlsub s\isactrlsub e{\isacharunderscore}{\kern0pt}inverse{\isacharparenright}{\kern0pt}%
\endisatagproof
\isanewline}%
\SNIP{lemma:BrakeComponent-allInstances-generic-oclIsKindOfBrakeComponent-9}{%
\isatagproof
\ \ \isakeywordONE{unfolding}\isamarkupfalse%
\ bot{\isacharunderscore}{\kern0pt}option{\isacharunderscore}{\kern0pt}def%
\endisatagproof
\isanewline}%
\SNIP{lemma:BrakeComponent-allInstances-generic-oclIsKindOfBrakeComponent-10}{%
\isatagproof
\ \ \isakeywordONE{by}\isamarkupfalse%
\ simp{\isacharunderscore}{\kern0pt}all\endisatagproof
\isadelimproof
\endisadelimproof
}%
\SNIP{lemma:ABSSensor-allInstances-generic-oclIsKindOfABSSensor-0}{%
\setisabellecontext{Brake{\isacharunderscore}{\kern0pt}System}%
\isakeywordONE{lemma}\isamarkupfalse%
\ ABSSensor{\isacharunderscore}{\kern0pt}allInstances{\isacharunderscore}{\kern0pt}generic{\isacharunderscore}{\kern0pt}oclIsKindOf\isactrlsub A\isactrlsub B\isactrlsub S\isactrlsub S\isactrlsub e\isactrlsub n\isactrlsub s\isactrlsub o\isactrlsub r{\isacharcolon}{\kern0pt}\isanewline}%
\SNIP{lemma:ABSSensor-allInstances-generic-oclIsKindOfABSSensor-1}{%
\ \ \isakeywordTWO{fixes}\isanewline}%
\SNIP{lemma:ABSSensor-allInstances-generic-oclIsKindOfABSSensor-2}{%
\ \ \ \ {\isasymtau}\ {\isacharcolon}{\kern0pt}{\isacharcolon}{\kern0pt}\ {\isachardoublequoteopen}{\isasymAA}\ st{\isachardoublequoteclose}\ \isakeywordTWO{and}\isanewline}%
\SNIP{lemma:ABSSensor-allInstances-generic-oclIsKindOfABSSensor-3}{%
\ \ \ \ pre{\isacharunderscore}{\kern0pt}post\ {\isacharcolon}{\kern0pt}{\isacharcolon}{\kern0pt}\ {\isachardoublequoteopen}{\isacharparenleft}{\kern0pt}{\isasymAA}{\isacharcomma}{\kern0pt}\ {\isasymAA}\ state{\isacharparenright}{\kern0pt}\ val{\isachardoublequoteclose}\isanewline}%
\SNIP{lemma:ABSSensor-allInstances-generic-oclIsKindOfABSSensor-4}{%
\ \ \isakeywordTWO{shows}\ {\isachardoublequoteopen}{\isasymtau}\ {\isasymTurnstile}\isanewline}%
\SNIP{lemma:ABSSensor-allInstances-generic-oclIsKindOfABSSensor-5}{%
\ \ \ \ {\isacharparenleft}{\kern0pt}{\isacharparenleft}{\kern0pt}OclAllInstances{\isacharunderscore}{\kern0pt}generic\ pre{\isacharunderscore}{\kern0pt}post\ ABSSensor{\isacharparenright}{\kern0pt}{\isacharminus}{\kern0pt}{\isachargreater}{\kern0pt}forAll\isactrlsub S\isactrlsub e\isactrlsub t{\isacharparenleft}{\kern0pt}X\ {\isacharbar}{\kern0pt}\ X\ {\isachardot}{\kern0pt}oclIsKindOf{\isacharparenleft}{\kern0pt}ABSSensor{\isacharparenright}{\kern0pt}{\isacharparenright}{\kern0pt}{\isacharparenright}{\kern0pt}{\isachardoublequoteclose}\isadelimproof
\endisadelimproof
\isanewline}%
\SNIP{lemma:ABSSensor-allInstances-generic-oclIsKindOfABSSensor-6}{%
\isadelimproof
\ \ \endisadelimproof
\isatagproof
\isakeywordONE{unfolding}\isamarkupfalse%
\ OclAllInstances{\isacharunderscore}{\kern0pt}generic{\isacharunderscore}{\kern0pt}defined{\isacharbrackleft}{\kern0pt}simplified\ OclValid{\isacharunderscore}{\kern0pt}def{\isacharbrackright}{\kern0pt}\ UML{\isacharunderscore}{\kern0pt}Set{\isachardot}{\kern0pt}OclForall{\isacharunderscore}{\kern0pt}def%
\endisatagproof
\isanewline}%
\SNIP{lemma:ABSSensor-allInstances-generic-oclIsKindOfABSSensor-7}{%
\isatagproof
\ \ \isakeywordONE{unfolding}\isamarkupfalse%
\ OclValid{\isacharunderscore}{\kern0pt}def\ OclAllInstances{\isacharunderscore}{\kern0pt}generic{\isacharunderscore}{\kern0pt}def\ OclIsKindOf\isactrlsub A\isactrlsub B\isactrlsub S\isactrlsub S\isactrlsub e\isactrlsub n\isactrlsub s\isactrlsub o\isactrlsub r{\isacharunderscore}{\kern0pt}ABSSensor%
\endisatagproof
\isanewline}%
\SNIP{lemma:ABSSensor-allInstances-generic-oclIsKindOfABSSensor-8}{%
\isatagproof
\ \ \isakeywordONE{apply}\isamarkupfalse%
{\isacharparenleft}{\kern0pt}subst\ {\isacharparenleft}{\kern0pt}{\isadigit{1}}\ {\isadigit{2}}\ {\isadigit{3}}{\isacharparenright}{\kern0pt}\ Abs{\isacharunderscore}{\kern0pt}Set\isactrlsub b\isactrlsub a\isactrlsub s\isactrlsub e{\isacharunderscore}{\kern0pt}inverse{\isacharparenright}{\kern0pt}%
\endisatagproof
\isanewline}%
\SNIP{lemma:ABSSensor-allInstances-generic-oclIsKindOfABSSensor-9}{%
\isatagproof
\ \ \isakeywordONE{unfolding}\isamarkupfalse%
\ bot{\isacharunderscore}{\kern0pt}option{\isacharunderscore}{\kern0pt}def%
\endisatagproof
\isanewline}%
\SNIP{lemma:ABSSensor-allInstances-generic-oclIsKindOfABSSensor-10}{%
\isatagproof
\ \ \isakeywordONE{by}\isamarkupfalse%
\ simp{\isacharunderscore}{\kern0pt}all\endisatagproof
\isadelimproof
\endisadelimproof
}%
\SNIP{lemma:BrakeCaliper-allInstances-generic-oclIsKindOfBrakeCaliper-0}{%
\setisabellecontext{Brake{\isacharunderscore}{\kern0pt}System}%
\isakeywordONE{lemma}\isamarkupfalse%
\ BrakeCaliper{\isacharunderscore}{\kern0pt}allInstances{\isacharunderscore}{\kern0pt}generic{\isacharunderscore}{\kern0pt}oclIsKindOf\isactrlsub B\isactrlsub r\isactrlsub a\isactrlsub k\isactrlsub e\isactrlsub C\isactrlsub a\isactrlsub l\isactrlsub i\isactrlsub p\isactrlsub e\isactrlsub r{\isacharcolon}{\kern0pt}\isanewline}%
\SNIP{lemma:BrakeCaliper-allInstances-generic-oclIsKindOfBrakeCaliper-1}{%
\ \ \isakeywordTWO{fixes}\isanewline}%
\SNIP{lemma:BrakeCaliper-allInstances-generic-oclIsKindOfBrakeCaliper-2}{%
\ \ \ \ {\isasymtau}\ {\isacharcolon}{\kern0pt}{\isacharcolon}{\kern0pt}\ {\isachardoublequoteopen}{\isasymAA}\ st{\isachardoublequoteclose}\ \isakeywordTWO{and}\isanewline}%
\SNIP{lemma:BrakeCaliper-allInstances-generic-oclIsKindOfBrakeCaliper-3}{%
\ \ \ \ pre{\isacharunderscore}{\kern0pt}post\ {\isacharcolon}{\kern0pt}{\isacharcolon}{\kern0pt}\ {\isachardoublequoteopen}{\isacharparenleft}{\kern0pt}{\isasymAA}{\isacharcomma}{\kern0pt}\ {\isasymAA}\ state{\isacharparenright}{\kern0pt}\ val{\isachardoublequoteclose}\isanewline}%
\SNIP{lemma:BrakeCaliper-allInstances-generic-oclIsKindOfBrakeCaliper-4}{%
\ \ \isakeywordTWO{shows}\ {\isachardoublequoteopen}{\isasymtau}\ {\isasymTurnstile}\isanewline}%
\SNIP{lemma:BrakeCaliper-allInstances-generic-oclIsKindOfBrakeCaliper-5}{%
\ \ \ \ {\isacharparenleft}{\kern0pt}{\isacharparenleft}{\kern0pt}OclAllInstances{\isacharunderscore}{\kern0pt}generic\ pre{\isacharunderscore}{\kern0pt}post\ BrakeCaliper{\isacharparenright}{\kern0pt}{\isacharminus}{\kern0pt}{\isachargreater}{\kern0pt}forAll\isactrlsub S\isactrlsub e\isactrlsub t{\isacharparenleft}{\kern0pt}X\ {\isacharbar}{\kern0pt}\ X\ {\isachardot}{\kern0pt}oclIsKindOf{\isacharparenleft}{\kern0pt}BrakeCaliper{\isacharparenright}{\kern0pt}{\isacharparenright}{\kern0pt}{\isacharparenright}{\kern0pt}{\isachardoublequoteclose}\isadelimproof
\endisadelimproof
\isanewline}%
\SNIP{lemma:BrakeCaliper-allInstances-generic-oclIsKindOfBrakeCaliper-6}{%
\isadelimproof
\ \ \endisadelimproof
\isatagproof
\isakeywordONE{unfolding}\isamarkupfalse%
\ OclAllInstances{\isacharunderscore}{\kern0pt}generic{\isacharunderscore}{\kern0pt}defined{\isacharbrackleft}{\kern0pt}simplified\ OclValid{\isacharunderscore}{\kern0pt}def{\isacharbrackright}{\kern0pt}\ UML{\isacharunderscore}{\kern0pt}Set{\isachardot}{\kern0pt}OclForall{\isacharunderscore}{\kern0pt}def%
\endisatagproof
\isanewline}%
\SNIP{lemma:BrakeCaliper-allInstances-generic-oclIsKindOfBrakeCaliper-7}{%
\isatagproof
\ \ \isakeywordONE{unfolding}\isamarkupfalse%
\ OclValid{\isacharunderscore}{\kern0pt}def\ OclAllInstances{\isacharunderscore}{\kern0pt}generic{\isacharunderscore}{\kern0pt}def\ OclIsKindOf\isactrlsub B\isactrlsub r\isactrlsub a\isactrlsub k\isactrlsub e\isactrlsub C\isactrlsub a\isactrlsub l\isactrlsub i\isactrlsub p\isactrlsub e\isactrlsub r{\isacharunderscore}{\kern0pt}BrakeCaliper%
\endisatagproof
\isanewline}%
\SNIP{lemma:BrakeCaliper-allInstances-generic-oclIsKindOfBrakeCaliper-8}{%
\isatagproof
\ \ \isakeywordONE{apply}\isamarkupfalse%
{\isacharparenleft}{\kern0pt}subst\ {\isacharparenleft}{\kern0pt}{\isadigit{1}}\ {\isadigit{2}}\ {\isadigit{3}}{\isacharparenright}{\kern0pt}\ Abs{\isacharunderscore}{\kern0pt}Set\isactrlsub b\isactrlsub a\isactrlsub s\isactrlsub e{\isacharunderscore}{\kern0pt}inverse{\isacharparenright}{\kern0pt}%
\endisatagproof
\isanewline}%
\SNIP{lemma:BrakeCaliper-allInstances-generic-oclIsKindOfBrakeCaliper-9}{%
\isatagproof
\ \ \isakeywordONE{unfolding}\isamarkupfalse%
\ bot{\isacharunderscore}{\kern0pt}option{\isacharunderscore}{\kern0pt}def%
\endisatagproof
\isanewline}%
\SNIP{lemma:BrakeCaliper-allInstances-generic-oclIsKindOfBrakeCaliper-10}{%
\isatagproof
\ \ \isakeywordONE{by}\isamarkupfalse%
\ simp{\isacharunderscore}{\kern0pt}all\endisatagproof
\isadelimproof
\endisadelimproof
}%
\SNIP{lemma:BrakeHose-allInstances-generic-oclIsKindOfBrakeHose-0}{%
\setisabellecontext{Brake{\isacharunderscore}{\kern0pt}System}%
\isakeywordONE{lemma}\isamarkupfalse%
\ BrakeHose{\isacharunderscore}{\kern0pt}allInstances{\isacharunderscore}{\kern0pt}generic{\isacharunderscore}{\kern0pt}oclIsKindOf\isactrlsub B\isactrlsub r\isactrlsub a\isactrlsub k\isactrlsub e\isactrlsub H\isactrlsub o\isactrlsub s\isactrlsub e{\isacharcolon}{\kern0pt}\isanewline}%
\SNIP{lemma:BrakeHose-allInstances-generic-oclIsKindOfBrakeHose-1}{%
\ \ \isakeywordTWO{fixes}\isanewline}%
\SNIP{lemma:BrakeHose-allInstances-generic-oclIsKindOfBrakeHose-2}{%
\ \ \ \ {\isasymtau}\ {\isacharcolon}{\kern0pt}{\isacharcolon}{\kern0pt}\ {\isachardoublequoteopen}{\isasymAA}\ st{\isachardoublequoteclose}\ \isakeywordTWO{and}\isanewline}%
\SNIP{lemma:BrakeHose-allInstances-generic-oclIsKindOfBrakeHose-3}{%
\ \ \ \ pre{\isacharunderscore}{\kern0pt}post\ {\isacharcolon}{\kern0pt}{\isacharcolon}{\kern0pt}\ {\isachardoublequoteopen}{\isacharparenleft}{\kern0pt}{\isasymAA}{\isacharcomma}{\kern0pt}\ {\isasymAA}\ state{\isacharparenright}{\kern0pt}\ val{\isachardoublequoteclose}\isanewline}%
\SNIP{lemma:BrakeHose-allInstances-generic-oclIsKindOfBrakeHose-4}{%
\ \ \isakeywordTWO{shows}\ {\isachardoublequoteopen}{\isasymtau}\ {\isasymTurnstile}\isanewline}%
\SNIP{lemma:BrakeHose-allInstances-generic-oclIsKindOfBrakeHose-5}{%
\ \ \ \ {\isacharparenleft}{\kern0pt}{\isacharparenleft}{\kern0pt}OclAllInstances{\isacharunderscore}{\kern0pt}generic\ pre{\isacharunderscore}{\kern0pt}post\ BrakeHose{\isacharparenright}{\kern0pt}{\isacharminus}{\kern0pt}{\isachargreater}{\kern0pt}forAll\isactrlsub S\isactrlsub e\isactrlsub t{\isacharparenleft}{\kern0pt}X\ {\isacharbar}{\kern0pt}\ X\ {\isachardot}{\kern0pt}oclIsKindOf{\isacharparenleft}{\kern0pt}BrakeHose{\isacharparenright}{\kern0pt}{\isacharparenright}{\kern0pt}{\isacharparenright}{\kern0pt}{\isachardoublequoteclose}\isadelimproof
\endisadelimproof
\isanewline}%
\SNIP{lemma:BrakeHose-allInstances-generic-oclIsKindOfBrakeHose-6}{%
\isadelimproof
\ \ \endisadelimproof
\isatagproof
\isakeywordONE{unfolding}\isamarkupfalse%
\ OclAllInstances{\isacharunderscore}{\kern0pt}generic{\isacharunderscore}{\kern0pt}defined{\isacharbrackleft}{\kern0pt}simplified\ OclValid{\isacharunderscore}{\kern0pt}def{\isacharbrackright}{\kern0pt}\ UML{\isacharunderscore}{\kern0pt}Set{\isachardot}{\kern0pt}OclForall{\isacharunderscore}{\kern0pt}def%
\endisatagproof
\isanewline}%
\SNIP{lemma:BrakeHose-allInstances-generic-oclIsKindOfBrakeHose-7}{%
\isatagproof
\ \ \isakeywordONE{unfolding}\isamarkupfalse%
\ OclValid{\isacharunderscore}{\kern0pt}def\ OclAllInstances{\isacharunderscore}{\kern0pt}generic{\isacharunderscore}{\kern0pt}def\ OclIsKindOf\isactrlsub B\isactrlsub r\isactrlsub a\isactrlsub k\isactrlsub e\isactrlsub H\isactrlsub o\isactrlsub s\isactrlsub e{\isacharunderscore}{\kern0pt}BrakeHose%
\endisatagproof
\isanewline}%
\SNIP{lemma:BrakeHose-allInstances-generic-oclIsKindOfBrakeHose-8}{%
\isatagproof
\ \ \isakeywordONE{apply}\isamarkupfalse%
{\isacharparenleft}{\kern0pt}subst\ {\isacharparenleft}{\kern0pt}{\isadigit{1}}\ {\isadigit{2}}\ {\isadigit{3}}{\isacharparenright}{\kern0pt}\ Abs{\isacharunderscore}{\kern0pt}Set\isactrlsub b\isactrlsub a\isactrlsub s\isactrlsub e{\isacharunderscore}{\kern0pt}inverse{\isacharparenright}{\kern0pt}%
\endisatagproof
\isanewline}%
\SNIP{lemma:BrakeHose-allInstances-generic-oclIsKindOfBrakeHose-9}{%
\isatagproof
\ \ \isakeywordONE{unfolding}\isamarkupfalse%
\ bot{\isacharunderscore}{\kern0pt}option{\isacharunderscore}{\kern0pt}def%
\endisatagproof
\isanewline}%
\SNIP{lemma:BrakeHose-allInstances-generic-oclIsKindOfBrakeHose-10}{%
\isatagproof
\ \ \isakeywordONE{by}\isamarkupfalse%
\ simp{\isacharunderscore}{\kern0pt}all\endisatagproof
\isadelimproof
\endisadelimproof
}%
\SNIP{lemma:BrakeDisk-allInstances-generic-oclIsKindOfBrakeDisk-0}{%
\setisabellecontext{Brake{\isacharunderscore}{\kern0pt}System}%
\isakeywordONE{lemma}\isamarkupfalse%
\ BrakeDisk{\isacharunderscore}{\kern0pt}allInstances{\isacharunderscore}{\kern0pt}generic{\isacharunderscore}{\kern0pt}oclIsKindOf\isactrlsub B\isactrlsub r\isactrlsub a\isactrlsub k\isactrlsub e\isactrlsub D\isactrlsub i\isactrlsub s\isactrlsub k{\isacharcolon}{\kern0pt}\isanewline}%
\SNIP{lemma:BrakeDisk-allInstances-generic-oclIsKindOfBrakeDisk-1}{%
\ \ \isakeywordTWO{fixes}\isanewline}%
\SNIP{lemma:BrakeDisk-allInstances-generic-oclIsKindOfBrakeDisk-2}{%
\ \ \ \ {\isasymtau}\ {\isacharcolon}{\kern0pt}{\isacharcolon}{\kern0pt}\ {\isachardoublequoteopen}{\isasymAA}\ st{\isachardoublequoteclose}\ \isakeywordTWO{and}\isanewline}%
\SNIP{lemma:BrakeDisk-allInstances-generic-oclIsKindOfBrakeDisk-3}{%
\ \ \ \ pre{\isacharunderscore}{\kern0pt}post\ {\isacharcolon}{\kern0pt}{\isacharcolon}{\kern0pt}\ {\isachardoublequoteopen}{\isacharparenleft}{\kern0pt}{\isasymAA}{\isacharcomma}{\kern0pt}\ {\isasymAA}\ state{\isacharparenright}{\kern0pt}\ val{\isachardoublequoteclose}\isanewline}%
\SNIP{lemma:BrakeDisk-allInstances-generic-oclIsKindOfBrakeDisk-4}{%
\ \ \isakeywordTWO{shows}\ {\isachardoublequoteopen}{\isasymtau}\ {\isasymTurnstile}\isanewline}%
\SNIP{lemma:BrakeDisk-allInstances-generic-oclIsKindOfBrakeDisk-5}{%
\ \ \ \ {\isacharparenleft}{\kern0pt}{\isacharparenleft}{\kern0pt}OclAllInstances{\isacharunderscore}{\kern0pt}generic\ pre{\isacharunderscore}{\kern0pt}post\ BrakeDisk{\isacharparenright}{\kern0pt}{\isacharminus}{\kern0pt}{\isachargreater}{\kern0pt}forAll\isactrlsub S\isactrlsub e\isactrlsub t{\isacharparenleft}{\kern0pt}X\ {\isacharbar}{\kern0pt}\ X\ {\isachardot}{\kern0pt}oclIsKindOf{\isacharparenleft}{\kern0pt}BrakeDisk{\isacharparenright}{\kern0pt}{\isacharparenright}{\kern0pt}{\isacharparenright}{\kern0pt}{\isachardoublequoteclose}\isadelimproof
\endisadelimproof
\isanewline}%
\SNIP{lemma:BrakeDisk-allInstances-generic-oclIsKindOfBrakeDisk-6}{%
\isadelimproof
\ \ \endisadelimproof
\isatagproof
\isakeywordONE{unfolding}\isamarkupfalse%
\ OclAllInstances{\isacharunderscore}{\kern0pt}generic{\isacharunderscore}{\kern0pt}defined{\isacharbrackleft}{\kern0pt}simplified\ OclValid{\isacharunderscore}{\kern0pt}def{\isacharbrackright}{\kern0pt}\ UML{\isacharunderscore}{\kern0pt}Set{\isachardot}{\kern0pt}OclForall{\isacharunderscore}{\kern0pt}def%
\endisatagproof
\isanewline}%
\SNIP{lemma:BrakeDisk-allInstances-generic-oclIsKindOfBrakeDisk-7}{%
\isatagproof
\ \ \isakeywordONE{unfolding}\isamarkupfalse%
\ OclValid{\isacharunderscore}{\kern0pt}def\ OclAllInstances{\isacharunderscore}{\kern0pt}generic{\isacharunderscore}{\kern0pt}def\ OclIsKindOf\isactrlsub B\isactrlsub r\isactrlsub a\isactrlsub k\isactrlsub e\isactrlsub D\isactrlsub i\isactrlsub s\isactrlsub k{\isacharunderscore}{\kern0pt}BrakeDisk%
\endisatagproof
\isanewline}%
\SNIP{lemma:BrakeDisk-allInstances-generic-oclIsKindOfBrakeDisk-8}{%
\isatagproof
\ \ \isakeywordONE{apply}\isamarkupfalse%
{\isacharparenleft}{\kern0pt}subst\ {\isacharparenleft}{\kern0pt}{\isadigit{1}}\ {\isadigit{2}}\ {\isadigit{3}}{\isacharparenright}{\kern0pt}\ Abs{\isacharunderscore}{\kern0pt}Set\isactrlsub b\isactrlsub a\isactrlsub s\isactrlsub e{\isacharunderscore}{\kern0pt}inverse{\isacharparenright}{\kern0pt}%
\endisatagproof
\isanewline}%
\SNIP{lemma:BrakeDisk-allInstances-generic-oclIsKindOfBrakeDisk-9}{%
\isatagproof
\ \ \isakeywordONE{unfolding}\isamarkupfalse%
\ bot{\isacharunderscore}{\kern0pt}option{\isacharunderscore}{\kern0pt}def%
\endisatagproof
\isanewline}%
\SNIP{lemma:BrakeDisk-allInstances-generic-oclIsKindOfBrakeDisk-10}{%
\isatagproof
\ \ \isakeywordONE{by}\isamarkupfalse%
\ simp{\isacharunderscore}{\kern0pt}all\endisatagproof
\isadelimproof
\endisadelimproof
}%
\SNIP{lemma:BrakePad-allInstances-generic-oclIsKindOfBrakePad-0}{%
\setisabellecontext{Brake{\isacharunderscore}{\kern0pt}System}%
\isakeywordONE{lemma}\isamarkupfalse%
\ BrakePad{\isacharunderscore}{\kern0pt}allInstances{\isacharunderscore}{\kern0pt}generic{\isacharunderscore}{\kern0pt}oclIsKindOf\isactrlsub B\isactrlsub r\isactrlsub a\isactrlsub k\isactrlsub e\isactrlsub P\isactrlsub a\isactrlsub d{\isacharcolon}{\kern0pt}\isanewline}%
\SNIP{lemma:BrakePad-allInstances-generic-oclIsKindOfBrakePad-1}{%
\ \ \isakeywordTWO{fixes}\isanewline}%
\SNIP{lemma:BrakePad-allInstances-generic-oclIsKindOfBrakePad-2}{%
\ \ \ \ {\isasymtau}\ {\isacharcolon}{\kern0pt}{\isacharcolon}{\kern0pt}\ {\isachardoublequoteopen}{\isasymAA}\ st{\isachardoublequoteclose}\ \isakeywordTWO{and}\isanewline}%
\SNIP{lemma:BrakePad-allInstances-generic-oclIsKindOfBrakePad-3}{%
\ \ \ \ pre{\isacharunderscore}{\kern0pt}post\ {\isacharcolon}{\kern0pt}{\isacharcolon}{\kern0pt}\ {\isachardoublequoteopen}{\isacharparenleft}{\kern0pt}{\isasymAA}{\isacharcomma}{\kern0pt}\ {\isasymAA}\ state{\isacharparenright}{\kern0pt}\ val{\isachardoublequoteclose}\isanewline}%
\SNIP{lemma:BrakePad-allInstances-generic-oclIsKindOfBrakePad-4}{%
\ \ \isakeywordTWO{shows}\ {\isachardoublequoteopen}{\isasymtau}\ {\isasymTurnstile}\isanewline}%
\SNIP{lemma:BrakePad-allInstances-generic-oclIsKindOfBrakePad-5}{%
\ \ \ \ {\isacharparenleft}{\kern0pt}{\isacharparenleft}{\kern0pt}OclAllInstances{\isacharunderscore}{\kern0pt}generic\ pre{\isacharunderscore}{\kern0pt}post\ BrakePad{\isacharparenright}{\kern0pt}{\isacharminus}{\kern0pt}{\isachargreater}{\kern0pt}forAll\isactrlsub S\isactrlsub e\isactrlsub t{\isacharparenleft}{\kern0pt}X\ {\isacharbar}{\kern0pt}\ X\ {\isachardot}{\kern0pt}oclIsKindOf{\isacharparenleft}{\kern0pt}BrakePad{\isacharparenright}{\kern0pt}{\isacharparenright}{\kern0pt}{\isacharparenright}{\kern0pt}{\isachardoublequoteclose}\isadelimproof
\endisadelimproof
\isanewline}%
\SNIP{lemma:BrakePad-allInstances-generic-oclIsKindOfBrakePad-6}{%
\isadelimproof
\ \ \endisadelimproof
\isatagproof
\isakeywordONE{unfolding}\isamarkupfalse%
\ OclAllInstances{\isacharunderscore}{\kern0pt}generic{\isacharunderscore}{\kern0pt}defined{\isacharbrackleft}{\kern0pt}simplified\ OclValid{\isacharunderscore}{\kern0pt}def{\isacharbrackright}{\kern0pt}\ UML{\isacharunderscore}{\kern0pt}Set{\isachardot}{\kern0pt}OclForall{\isacharunderscore}{\kern0pt}def%
\endisatagproof
\isanewline}%
\SNIP{lemma:BrakePad-allInstances-generic-oclIsKindOfBrakePad-7}{%
\isatagproof
\ \ \isakeywordONE{unfolding}\isamarkupfalse%
\ OclValid{\isacharunderscore}{\kern0pt}def\ OclAllInstances{\isacharunderscore}{\kern0pt}generic{\isacharunderscore}{\kern0pt}def\ OclIsKindOf\isactrlsub B\isactrlsub r\isactrlsub a\isactrlsub k\isactrlsub e\isactrlsub P\isactrlsub a\isactrlsub d{\isacharunderscore}{\kern0pt}BrakePad%
\endisatagproof
\isanewline}%
\SNIP{lemma:BrakePad-allInstances-generic-oclIsKindOfBrakePad-8}{%
\isatagproof
\ \ \isakeywordONE{apply}\isamarkupfalse%
{\isacharparenleft}{\kern0pt}subst\ {\isacharparenleft}{\kern0pt}{\isadigit{1}}\ {\isadigit{2}}\ {\isadigit{3}}{\isacharparenright}{\kern0pt}\ Abs{\isacharunderscore}{\kern0pt}Set\isactrlsub b\isactrlsub a\isactrlsub s\isactrlsub e{\isacharunderscore}{\kern0pt}inverse{\isacharparenright}{\kern0pt}%
\endisatagproof
\isanewline}%
\SNIP{lemma:BrakePad-allInstances-generic-oclIsKindOfBrakePad-9}{%
\isatagproof
\ \ \isakeywordONE{unfolding}\isamarkupfalse%
\ bot{\isacharunderscore}{\kern0pt}option{\isacharunderscore}{\kern0pt}def%
\endisatagproof
\isanewline}%
\SNIP{lemma:BrakePad-allInstances-generic-oclIsKindOfBrakePad-10}{%
\isatagproof
\ \ \isakeywordONE{by}\isamarkupfalse%
\ simp{\isacharunderscore}{\kern0pt}all\endisatagproof
\isadelimproof
\endisadelimproof
}%
\SNIP{lemma:CAD-Model-allInstances-generic-oclIsKindOfCAD-Model-0}{%
\setisabellecontext{Brake{\isacharunderscore}{\kern0pt}System}%
\isakeywordONE{lemma}\isamarkupfalse%
\ CAD{\isacharunderscore}{\kern0pt}Model{\isacharunderscore}{\kern0pt}allInstances{\isacharunderscore}{\kern0pt}generic{\isacharunderscore}{\kern0pt}oclIsKindOf\isactrlsub C\isactrlsub A\isactrlsub D\isactrlsub {\isacharunderscore}{\kern0pt}\isactrlsub M\isactrlsub o\isactrlsub d\isactrlsub e\isactrlsub l{\isacharcolon}{\kern0pt}\isanewline}%
\SNIP{lemma:CAD-Model-allInstances-generic-oclIsKindOfCAD-Model-1}{%
\ \ \isakeywordTWO{fixes}\isanewline}%
\SNIP{lemma:CAD-Model-allInstances-generic-oclIsKindOfCAD-Model-2}{%
\ \ \ \ {\isasymtau}\ {\isacharcolon}{\kern0pt}{\isacharcolon}{\kern0pt}\ {\isachardoublequoteopen}{\isasymAA}\ st{\isachardoublequoteclose}\ \isakeywordTWO{and}\isanewline}%
\SNIP{lemma:CAD-Model-allInstances-generic-oclIsKindOfCAD-Model-3}{%
\ \ \ \ pre{\isacharunderscore}{\kern0pt}post\ {\isacharcolon}{\kern0pt}{\isacharcolon}{\kern0pt}\ {\isachardoublequoteopen}{\isacharparenleft}{\kern0pt}{\isasymAA}{\isacharcomma}{\kern0pt}\ {\isasymAA}\ state{\isacharparenright}{\kern0pt}\ val{\isachardoublequoteclose}\isanewline}%
\SNIP{lemma:CAD-Model-allInstances-generic-oclIsKindOfCAD-Model-4}{%
\ \ \isakeywordTWO{shows}\ {\isachardoublequoteopen}{\isasymtau}\ {\isasymTurnstile}\isanewline}%
\SNIP{lemma:CAD-Model-allInstances-generic-oclIsKindOfCAD-Model-5}{%
\ \ \ \ {\isacharparenleft}{\kern0pt}{\isacharparenleft}{\kern0pt}OclAllInstances{\isacharunderscore}{\kern0pt}generic\ pre{\isacharunderscore}{\kern0pt}post\ CAD{\isacharunderscore}{\kern0pt}Model{\isacharparenright}{\kern0pt}{\isacharminus}{\kern0pt}{\isachargreater}{\kern0pt}forAll\isactrlsub S\isactrlsub e\isactrlsub t{\isacharparenleft}{\kern0pt}X\ {\isacharbar}{\kern0pt}\ X\ {\isachardot}{\kern0pt}oclIsKindOf{\isacharparenleft}{\kern0pt}CAD{\isacharunderscore}{\kern0pt}Model{\isacharparenright}{\kern0pt}{\isacharparenright}{\kern0pt}{\isacharparenright}{\kern0pt}{\isachardoublequoteclose}\isadelimproof
\endisadelimproof
\isanewline}%
\SNIP{lemma:CAD-Model-allInstances-generic-oclIsKindOfCAD-Model-6}{%
\isadelimproof
\ \ \endisadelimproof
\isatagproof
\isakeywordONE{unfolding}\isamarkupfalse%
\ OclAllInstances{\isacharunderscore}{\kern0pt}generic{\isacharunderscore}{\kern0pt}defined{\isacharbrackleft}{\kern0pt}simplified\ OclValid{\isacharunderscore}{\kern0pt}def{\isacharbrackright}{\kern0pt}\ UML{\isacharunderscore}{\kern0pt}Set{\isachardot}{\kern0pt}OclForall{\isacharunderscore}{\kern0pt}def%
\endisatagproof
\isanewline}%
\SNIP{lemma:CAD-Model-allInstances-generic-oclIsKindOfCAD-Model-7}{%
\isatagproof
\ \ \isakeywordONE{unfolding}\isamarkupfalse%
\ OclValid{\isacharunderscore}{\kern0pt}def\ OclAllInstances{\isacharunderscore}{\kern0pt}generic{\isacharunderscore}{\kern0pt}def\ OclIsKindOf\isactrlsub C\isactrlsub A\isactrlsub D\isactrlsub {\isacharunderscore}{\kern0pt}\isactrlsub M\isactrlsub o\isactrlsub d\isactrlsub e\isactrlsub l{\isacharunderscore}{\kern0pt}CAD{\isacharunderscore}{\kern0pt}Model%
\endisatagproof
\isanewline}%
\SNIP{lemma:CAD-Model-allInstances-generic-oclIsKindOfCAD-Model-8}{%
\isatagproof
\ \ \isakeywordONE{apply}\isamarkupfalse%
{\isacharparenleft}{\kern0pt}subst\ {\isacharparenleft}{\kern0pt}{\isadigit{1}}\ {\isadigit{2}}\ {\isadigit{3}}{\isacharparenright}{\kern0pt}\ Abs{\isacharunderscore}{\kern0pt}Set\isactrlsub b\isactrlsub a\isactrlsub s\isactrlsub e{\isacharunderscore}{\kern0pt}inverse{\isacharparenright}{\kern0pt}%
\endisatagproof
\isanewline}%
\SNIP{lemma:CAD-Model-allInstances-generic-oclIsKindOfCAD-Model-9}{%
\isatagproof
\ \ \isakeywordONE{unfolding}\isamarkupfalse%
\ bot{\isacharunderscore}{\kern0pt}option{\isacharunderscore}{\kern0pt}def%
\endisatagproof
\isanewline}%
\SNIP{lemma:CAD-Model-allInstances-generic-oclIsKindOfCAD-Model-10}{%
\isatagproof
\ \ \isakeywordONE{by}\isamarkupfalse%
\ simp{\isacharunderscore}{\kern0pt}all\endisatagproof
\isadelimproof
\endisadelimproof
}%
\SNIP{lemma:Namespace-allInstances-generic-oclIsKindOfNamespace-0}{%
\setisabellecontext{Brake{\isacharunderscore}{\kern0pt}System}%
\isakeywordONE{lemma}\isamarkupfalse%
\ Namespace{\isacharunderscore}{\kern0pt}allInstances{\isacharunderscore}{\kern0pt}generic{\isacharunderscore}{\kern0pt}oclIsKindOf\isactrlsub N\isactrlsub a\isactrlsub m\isactrlsub e\isactrlsub s\isactrlsub p\isactrlsub a\isactrlsub c\isactrlsub e{\isacharcolon}{\kern0pt}\isanewline}%
\SNIP{lemma:Namespace-allInstances-generic-oclIsKindOfNamespace-1}{%
\ \ \isakeywordTWO{fixes}\isanewline}%
\SNIP{lemma:Namespace-allInstances-generic-oclIsKindOfNamespace-2}{%
\ \ \ \ {\isasymtau}\ {\isacharcolon}{\kern0pt}{\isacharcolon}{\kern0pt}\ {\isachardoublequoteopen}{\isasymAA}\ st{\isachardoublequoteclose}\ \isakeywordTWO{and}\isanewline}%
\SNIP{lemma:Namespace-allInstances-generic-oclIsKindOfNamespace-3}{%
\ \ \ \ pre{\isacharunderscore}{\kern0pt}post\ {\isacharcolon}{\kern0pt}{\isacharcolon}{\kern0pt}\ {\isachardoublequoteopen}{\isacharparenleft}{\kern0pt}{\isasymAA}{\isacharcomma}{\kern0pt}\ {\isasymAA}\ state{\isacharparenright}{\kern0pt}\ val{\isachardoublequoteclose}\isanewline}%
\SNIP{lemma:Namespace-allInstances-generic-oclIsKindOfNamespace-4}{%
\ \ \isakeywordTWO{shows}\ {\isachardoublequoteopen}{\isasymtau}\ {\isasymTurnstile}\isanewline}%
\SNIP{lemma:Namespace-allInstances-generic-oclIsKindOfNamespace-5}{%
\ \ \ \ {\isacharparenleft}{\kern0pt}{\isacharparenleft}{\kern0pt}OclAllInstances{\isacharunderscore}{\kern0pt}generic\ pre{\isacharunderscore}{\kern0pt}post\ Namespace{\isacharparenright}{\kern0pt}{\isacharminus}{\kern0pt}{\isachargreater}{\kern0pt}forAll\isactrlsub S\isactrlsub e\isactrlsub t{\isacharparenleft}{\kern0pt}X\ {\isacharbar}{\kern0pt}\ X\ {\isachardot}{\kern0pt}oclIsKindOf{\isacharparenleft}{\kern0pt}Namespace{\isacharparenright}{\kern0pt}{\isacharparenright}{\kern0pt}{\isacharparenright}{\kern0pt}{\isachardoublequoteclose}\isadelimproof
\endisadelimproof
\isanewline}%
\SNIP{lemma:Namespace-allInstances-generic-oclIsKindOfNamespace-6}{%
\isadelimproof
\ \ \endisadelimproof
\isatagproof
\isakeywordONE{unfolding}\isamarkupfalse%
\ OclAllInstances{\isacharunderscore}{\kern0pt}generic{\isacharunderscore}{\kern0pt}defined{\isacharbrackleft}{\kern0pt}simplified\ OclValid{\isacharunderscore}{\kern0pt}def{\isacharbrackright}{\kern0pt}\ UML{\isacharunderscore}{\kern0pt}Set{\isachardot}{\kern0pt}OclForall{\isacharunderscore}{\kern0pt}def%
\endisatagproof
\isanewline}%
\SNIP{lemma:Namespace-allInstances-generic-oclIsKindOfNamespace-7}{%
\isatagproof
\ \ \isakeywordONE{unfolding}\isamarkupfalse%
\ OclValid{\isacharunderscore}{\kern0pt}def\ OclAllInstances{\isacharunderscore}{\kern0pt}generic{\isacharunderscore}{\kern0pt}def\ OclIsKindOf\isactrlsub N\isactrlsub a\isactrlsub m\isactrlsub e\isactrlsub s\isactrlsub p\isactrlsub a\isactrlsub c\isactrlsub e{\isacharunderscore}{\kern0pt}Namespace%
\endisatagproof
\isanewline}%
\SNIP{lemma:Namespace-allInstances-generic-oclIsKindOfNamespace-8}{%
\isatagproof
\ \ \isakeywordONE{apply}\isamarkupfalse%
{\isacharparenleft}{\kern0pt}subst\ {\isacharparenleft}{\kern0pt}{\isadigit{1}}\ {\isadigit{2}}\ {\isadigit{3}}{\isacharparenright}{\kern0pt}\ Abs{\isacharunderscore}{\kern0pt}Set\isactrlsub b\isactrlsub a\isactrlsub s\isactrlsub e{\isacharunderscore}{\kern0pt}inverse{\isacharparenright}{\kern0pt}%
\endisatagproof
\isanewline}%
\SNIP{lemma:Namespace-allInstances-generic-oclIsKindOfNamespace-9}{%
\isatagproof
\ \ \isakeywordONE{unfolding}\isamarkupfalse%
\ bot{\isacharunderscore}{\kern0pt}option{\isacharunderscore}{\kern0pt}def%
\endisatagproof
\isanewline}%
\SNIP{lemma:Namespace-allInstances-generic-oclIsKindOfNamespace-10}{%
\isatagproof
\ \ \isakeywordONE{by}\isamarkupfalse%
\ simp{\isacharunderscore}{\kern0pt}all\endisatagproof
\isadelimproof
\endisadelimproof
}%
\SNIP{lemma:Parameter-allInstances-generic-oclIsKindOfParameter-0}{%
\setisabellecontext{Brake{\isacharunderscore}{\kern0pt}System}%
\isakeywordONE{lemma}\isamarkupfalse%
\ Parameter{\isacharunderscore}{\kern0pt}allInstances{\isacharunderscore}{\kern0pt}generic{\isacharunderscore}{\kern0pt}oclIsKindOf\isactrlsub P\isactrlsub a\isactrlsub r\isactrlsub a\isactrlsub m\isactrlsub e\isactrlsub t\isactrlsub e\isactrlsub r{\isacharcolon}{\kern0pt}\isanewline}%
\SNIP{lemma:Parameter-allInstances-generic-oclIsKindOfParameter-1}{%
\ \ \isakeywordTWO{fixes}\isanewline}%
\SNIP{lemma:Parameter-allInstances-generic-oclIsKindOfParameter-2}{%
\ \ \ \ {\isasymtau}\ {\isacharcolon}{\kern0pt}{\isacharcolon}{\kern0pt}\ {\isachardoublequoteopen}{\isasymAA}\ st{\isachardoublequoteclose}\ \isakeywordTWO{and}\isanewline}%
\SNIP{lemma:Parameter-allInstances-generic-oclIsKindOfParameter-3}{%
\ \ \ \ pre{\isacharunderscore}{\kern0pt}post\ {\isacharcolon}{\kern0pt}{\isacharcolon}{\kern0pt}\ {\isachardoublequoteopen}{\isacharparenleft}{\kern0pt}{\isasymAA}{\isacharcomma}{\kern0pt}\ {\isasymAA}\ state{\isacharparenright}{\kern0pt}\ val{\isachardoublequoteclose}\isanewline}%
\SNIP{lemma:Parameter-allInstances-generic-oclIsKindOfParameter-4}{%
\ \ \isakeywordTWO{shows}\ {\isachardoublequoteopen}{\isasymtau}\ {\isasymTurnstile}\isanewline}%
\SNIP{lemma:Parameter-allInstances-generic-oclIsKindOfParameter-5}{%
\ \ \ \ {\isacharparenleft}{\kern0pt}{\isacharparenleft}{\kern0pt}OclAllInstances{\isacharunderscore}{\kern0pt}generic\ pre{\isacharunderscore}{\kern0pt}post\ Parameter{\isacharparenright}{\kern0pt}{\isacharminus}{\kern0pt}{\isachargreater}{\kern0pt}forAll\isactrlsub S\isactrlsub e\isactrlsub t{\isacharparenleft}{\kern0pt}X\ {\isacharbar}{\kern0pt}\ X\ {\isachardot}{\kern0pt}oclIsKindOf{\isacharparenleft}{\kern0pt}Parameter{\isacharparenright}{\kern0pt}{\isacharparenright}{\kern0pt}{\isacharparenright}{\kern0pt}{\isachardoublequoteclose}\isadelimproof
\endisadelimproof
\isanewline}%
\SNIP{lemma:Parameter-allInstances-generic-oclIsKindOfParameter-6}{%
\isadelimproof
\ \ \endisadelimproof
\isatagproof
\isakeywordONE{unfolding}\isamarkupfalse%
\ OclAllInstances{\isacharunderscore}{\kern0pt}generic{\isacharunderscore}{\kern0pt}defined{\isacharbrackleft}{\kern0pt}simplified\ OclValid{\isacharunderscore}{\kern0pt}def{\isacharbrackright}{\kern0pt}\ UML{\isacharunderscore}{\kern0pt}Set{\isachardot}{\kern0pt}OclForall{\isacharunderscore}{\kern0pt}def%
\endisatagproof
\isanewline}%
\SNIP{lemma:Parameter-allInstances-generic-oclIsKindOfParameter-7}{%
\isatagproof
\ \ \isakeywordONE{unfolding}\isamarkupfalse%
\ OclValid{\isacharunderscore}{\kern0pt}def\ OclAllInstances{\isacharunderscore}{\kern0pt}generic{\isacharunderscore}{\kern0pt}def\ OclIsKindOf\isactrlsub P\isactrlsub a\isactrlsub r\isactrlsub a\isactrlsub m\isactrlsub e\isactrlsub t\isactrlsub e\isactrlsub r{\isacharunderscore}{\kern0pt}Parameter%
\endisatagproof
\isanewline}%
\SNIP{lemma:Parameter-allInstances-generic-oclIsKindOfParameter-8}{%
\isatagproof
\ \ \isakeywordONE{apply}\isamarkupfalse%
{\isacharparenleft}{\kern0pt}subst\ {\isacharparenleft}{\kern0pt}{\isadigit{1}}\ {\isadigit{2}}\ {\isadigit{3}}{\isacharparenright}{\kern0pt}\ Abs{\isacharunderscore}{\kern0pt}Set\isactrlsub b\isactrlsub a\isactrlsub s\isactrlsub e{\isacharunderscore}{\kern0pt}inverse{\isacharparenright}{\kern0pt}%
\endisatagproof
\isanewline}%
\SNIP{lemma:Parameter-allInstances-generic-oclIsKindOfParameter-9}{%
\isatagproof
\ \ \isakeywordONE{unfolding}\isamarkupfalse%
\ bot{\isacharunderscore}{\kern0pt}option{\isacharunderscore}{\kern0pt}def%
\endisatagproof
\isanewline}%
\SNIP{lemma:Parameter-allInstances-generic-oclIsKindOfParameter-10}{%
\isatagproof
\ \ \isakeywordONE{by}\isamarkupfalse%
\ simp{\isacharunderscore}{\kern0pt}all\endisatagproof
\isadelimproof
\endisadelimproof
}%
\SNIP{lemma:NumericParameter-allInstances-generic-oclIsKindOfNumericParameter-0}{%
\setisabellecontext{Brake{\isacharunderscore}{\kern0pt}System}%
\isakeywordONE{lemma}\isamarkupfalse%
\ NumericParameter{\isacharunderscore}{\kern0pt}allInstances{\isacharunderscore}{\kern0pt}generic{\isacharunderscore}{\kern0pt}oclIsKindOf\isactrlsub N\isactrlsub u\isactrlsub m\isactrlsub e\isactrlsub r\isactrlsub i\isactrlsub c\isactrlsub P\isactrlsub a\isactrlsub r\isactrlsub a\isactrlsub m\isactrlsub e\isactrlsub t\isactrlsub e\isactrlsub r{\isacharcolon}{\kern0pt}\isanewline}%
\SNIP{lemma:NumericParameter-allInstances-generic-oclIsKindOfNumericParameter-1}{%
\ \ \isakeywordTWO{fixes}\isanewline}%
\SNIP{lemma:NumericParameter-allInstances-generic-oclIsKindOfNumericParameter-2}{%
\ \ \ \ {\isasymtau}\ {\isacharcolon}{\kern0pt}{\isacharcolon}{\kern0pt}\ {\isachardoublequoteopen}{\isasymAA}\ st{\isachardoublequoteclose}\ \isakeywordTWO{and}\isanewline}%
\SNIP{lemma:NumericParameter-allInstances-generic-oclIsKindOfNumericParameter-3}{%
\ \ \ \ pre{\isacharunderscore}{\kern0pt}post\ {\isacharcolon}{\kern0pt}{\isacharcolon}{\kern0pt}\ {\isachardoublequoteopen}{\isacharparenleft}{\kern0pt}{\isasymAA}{\isacharcomma}{\kern0pt}\ {\isasymAA}\ state{\isacharparenright}{\kern0pt}\ val{\isachardoublequoteclose}\isanewline}%
\SNIP{lemma:NumericParameter-allInstances-generic-oclIsKindOfNumericParameter-4}{%
\ \ \isakeywordTWO{shows}\ {\isachardoublequoteopen}{\isasymtau}\ {\isasymTurnstile}\ {\isacharparenleft}{\kern0pt}{\isacharparenleft}{\kern0pt}OclAllInstances{\isacharunderscore}{\kern0pt}generic\ pre{\isacharunderscore}{\kern0pt}post\ NumericParameter{\isacharparenright}{\kern0pt}\isanewline}%
\SNIP{lemma:NumericParameter-allInstances-generic-oclIsKindOfNumericParameter-5}{%
\ \ \ \ \ \ \ \ \ \ \ \ \ \ \ \ \ \ {\isacharminus}{\kern0pt}{\isachargreater}{\kern0pt}forAll\isactrlsub S\isactrlsub e\isactrlsub t{\isacharparenleft}{\kern0pt}X\ {\isacharbar}{\kern0pt}\ X\ {\isachardot}{\kern0pt}oclIsKindOf{\isacharparenleft}{\kern0pt}NumericParameter{\isacharparenright}{\kern0pt}{\isacharparenright}{\kern0pt}{\isacharparenright}{\kern0pt}{\isachardoublequoteclose}\isadelimproof
\endisadelimproof
\isanewline}%
\SNIP{lemma:NumericParameter-allInstances-generic-oclIsKindOfNumericParameter-6}{%
\isadelimproof
\ \ \endisadelimproof
\isatagproof
\isakeywordONE{unfolding}\isamarkupfalse%
\ OclAllInstances{\isacharunderscore}{\kern0pt}generic{\isacharunderscore}{\kern0pt}defined{\isacharbrackleft}{\kern0pt}simplified\ OclValid{\isacharunderscore}{\kern0pt}def{\isacharbrackright}{\kern0pt}\ UML{\isacharunderscore}{\kern0pt}Set{\isachardot}{\kern0pt}OclForall{\isacharunderscore}{\kern0pt}def%
\endisatagproof
\isanewline}%
\SNIP{lemma:NumericParameter-allInstances-generic-oclIsKindOfNumericParameter-7}{%
\isatagproof
\ \ \isakeywordONE{unfolding}\isamarkupfalse%
\ OclValid{\isacharunderscore}{\kern0pt}def\ OclAllInstances{\isacharunderscore}{\kern0pt}generic{\isacharunderscore}{\kern0pt}def\ OclIsKindOf\isactrlsub N\isactrlsub u\isactrlsub m\isactrlsub e\isactrlsub r\isactrlsub i\isactrlsub c\isactrlsub P\isactrlsub a\isactrlsub r\isactrlsub a\isactrlsub m\isactrlsub e\isactrlsub t\isactrlsub e\isactrlsub r{\isacharunderscore}{\kern0pt}NumericParameter%
\endisatagproof
\isanewline}%
\SNIP{lemma:NumericParameter-allInstances-generic-oclIsKindOfNumericParameter-8}{%
\isatagproof
\ \ \isakeywordONE{apply}\isamarkupfalse%
{\isacharparenleft}{\kern0pt}subst\ {\isacharparenleft}{\kern0pt}{\isadigit{1}}\ {\isadigit{2}}\ {\isadigit{3}}{\isacharparenright}{\kern0pt}\ Abs{\isacharunderscore}{\kern0pt}Set\isactrlsub b\isactrlsub a\isactrlsub s\isactrlsub e{\isacharunderscore}{\kern0pt}inverse{\isacharparenright}{\kern0pt}%
\endisatagproof
\isanewline}%
\SNIP{lemma:NumericParameter-allInstances-generic-oclIsKindOfNumericParameter-9}{%
\isatagproof
\ \ \isakeywordONE{unfolding}\isamarkupfalse%
\ bot{\isacharunderscore}{\kern0pt}option{\isacharunderscore}{\kern0pt}def%
\endisatagproof
\isanewline}%
\SNIP{lemma:NumericParameter-allInstances-generic-oclIsKindOfNumericParameter-10}{%
\isatagproof
\ \ \isakeywordONE{by}\isamarkupfalse%
\ simp{\isacharunderscore}{\kern0pt}all\endisatagproof
\isadelimproof
\endisadelimproof
}%
\SNIP{lemma:StringParameter-allInstances-generic-oclIsKindOfStringParameter-0}{%
\setisabellecontext{Brake{\isacharunderscore}{\kern0pt}System}%
\isakeywordONE{lemma}\isamarkupfalse%
\ StringParameter{\isacharunderscore}{\kern0pt}allInstances{\isacharunderscore}{\kern0pt}generic{\isacharunderscore}{\kern0pt}oclIsKindOf\isactrlsub S\isactrlsub t\isactrlsub r\isactrlsub i\isactrlsub n\isactrlsub g\isactrlsub P\isactrlsub a\isactrlsub r\isactrlsub a\isactrlsub m\isactrlsub e\isactrlsub t\isactrlsub e\isactrlsub r{\isacharcolon}{\kern0pt}\isanewline}%
\SNIP{lemma:StringParameter-allInstances-generic-oclIsKindOfStringParameter-1}{%
\ \ \isakeywordTWO{fixes}\isanewline}%
\SNIP{lemma:StringParameter-allInstances-generic-oclIsKindOfStringParameter-2}{%
\ \ \ \ {\isasymtau}\ {\isacharcolon}{\kern0pt}{\isacharcolon}{\kern0pt}\ {\isachardoublequoteopen}{\isasymAA}\ st{\isachardoublequoteclose}\ \isakeywordTWO{and}\isanewline}%
\SNIP{lemma:StringParameter-allInstances-generic-oclIsKindOfStringParameter-3}{%
\ \ \ \ pre{\isacharunderscore}{\kern0pt}post\ {\isacharcolon}{\kern0pt}{\isacharcolon}{\kern0pt}\ {\isachardoublequoteopen}{\isacharparenleft}{\kern0pt}{\isasymAA}{\isacharcomma}{\kern0pt}\ {\isasymAA}\ state{\isacharparenright}{\kern0pt}\ val{\isachardoublequoteclose}\isanewline}%
\SNIP{lemma:StringParameter-allInstances-generic-oclIsKindOfStringParameter-4}{%
\ \ \isakeywordTWO{shows}\ {\isachardoublequoteopen}{\isasymtau}\ {\isasymTurnstile}\ {\isacharparenleft}{\kern0pt}{\isacharparenleft}{\kern0pt}OclAllInstances{\isacharunderscore}{\kern0pt}generic\ pre{\isacharunderscore}{\kern0pt}post\ StringParameter{\isacharparenright}{\kern0pt}\isanewline}%
\SNIP{lemma:StringParameter-allInstances-generic-oclIsKindOfStringParameter-5}{%
\ \ \ \ \ \ \ \ \ \ \ \ \ \ \ \ \ \ {\isacharminus}{\kern0pt}{\isachargreater}{\kern0pt}forAll\isactrlsub S\isactrlsub e\isactrlsub t{\isacharparenleft}{\kern0pt}X\ {\isacharbar}{\kern0pt}\ X\ {\isachardot}{\kern0pt}oclIsKindOf{\isacharparenleft}{\kern0pt}StringParameter{\isacharparenright}{\kern0pt}{\isacharparenright}{\kern0pt}{\isacharparenright}{\kern0pt}{\isachardoublequoteclose}\isadelimproof
\endisadelimproof
\isanewline}%
\SNIP{lemma:StringParameter-allInstances-generic-oclIsKindOfStringParameter-6}{%
\isadelimproof
\ \ \endisadelimproof
\isatagproof
\isakeywordONE{unfolding}\isamarkupfalse%
\ OclAllInstances{\isacharunderscore}{\kern0pt}generic{\isacharunderscore}{\kern0pt}defined{\isacharbrackleft}{\kern0pt}simplified\ OclValid{\isacharunderscore}{\kern0pt}def{\isacharbrackright}{\kern0pt}\ UML{\isacharunderscore}{\kern0pt}Set{\isachardot}{\kern0pt}OclForall{\isacharunderscore}{\kern0pt}def%
\endisatagproof
\isanewline}%
\SNIP{lemma:StringParameter-allInstances-generic-oclIsKindOfStringParameter-7}{%
\isatagproof
\ \ \isakeywordONE{unfolding}\isamarkupfalse%
\ OclValid{\isacharunderscore}{\kern0pt}def\ OclAllInstances{\isacharunderscore}{\kern0pt}generic{\isacharunderscore}{\kern0pt}def\ OclIsKindOf\isactrlsub S\isactrlsub t\isactrlsub r\isactrlsub i\isactrlsub n\isactrlsub g\isactrlsub P\isactrlsub a\isactrlsub r\isactrlsub a\isactrlsub m\isactrlsub e\isactrlsub t\isactrlsub e\isactrlsub r{\isacharunderscore}{\kern0pt}StringParameter%
\endisatagproof
\isanewline}%
\SNIP{lemma:StringParameter-allInstances-generic-oclIsKindOfStringParameter-8}{%
\isatagproof
\ \ \isakeywordONE{apply}\isamarkupfalse%
{\isacharparenleft}{\kern0pt}subst\ {\isacharparenleft}{\kern0pt}{\isadigit{1}}\ {\isadigit{2}}\ {\isadigit{3}}{\isacharparenright}{\kern0pt}\ Abs{\isacharunderscore}{\kern0pt}Set\isactrlsub b\isactrlsub a\isactrlsub s\isactrlsub e{\isacharunderscore}{\kern0pt}inverse{\isacharparenright}{\kern0pt}%
\endisatagproof
\isanewline}%
\SNIP{lemma:StringParameter-allInstances-generic-oclIsKindOfStringParameter-9}{%
\isatagproof
\ \ \isakeywordONE{unfolding}\isamarkupfalse%
\ bot{\isacharunderscore}{\kern0pt}option{\isacharunderscore}{\kern0pt}def%
\endisatagproof
\isanewline}%
\SNIP{lemma:StringParameter-allInstances-generic-oclIsKindOfStringParameter-10}{%
\isatagproof
\ \ \isakeywordONE{by}\isamarkupfalse%
\ simp{\isacharunderscore}{\kern0pt}all\endisatagproof
\isadelimproof
\endisadelimproof
}%
\SNIP{lemma:BooleanParameter-allInstances-generic-oclIsKindOfBooleanParameter-0}{%
\setisabellecontext{Brake{\isacharunderscore}{\kern0pt}System}%
\isakeywordONE{lemma}\isamarkupfalse%
\ BooleanParameter{\isacharunderscore}{\kern0pt}allInstances{\isacharunderscore}{\kern0pt}generic{\isacharunderscore}{\kern0pt}oclIsKindOf\isactrlsub B\isactrlsub o\isactrlsub o\isactrlsub l\isactrlsub e\isactrlsub a\isactrlsub n\isactrlsub P\isactrlsub a\isactrlsub r\isactrlsub a\isactrlsub m\isactrlsub e\isactrlsub t\isactrlsub e\isactrlsub r{\isacharcolon}{\kern0pt}\isanewline}%
\SNIP{lemma:BooleanParameter-allInstances-generic-oclIsKindOfBooleanParameter-1}{%
\ \ \isakeywordTWO{fixes}\isanewline}%
\SNIP{lemma:BooleanParameter-allInstances-generic-oclIsKindOfBooleanParameter-2}{%
\ \ \ \ {\isasymtau}\ {\isacharcolon}{\kern0pt}{\isacharcolon}{\kern0pt}\ {\isachardoublequoteopen}{\isasymAA}\ st{\isachardoublequoteclose}\ \isakeywordTWO{and}\isanewline}%
\SNIP{lemma:BooleanParameter-allInstances-generic-oclIsKindOfBooleanParameter-3}{%
\ \ \ \ pre{\isacharunderscore}{\kern0pt}post\ {\isacharcolon}{\kern0pt}{\isacharcolon}{\kern0pt}\ {\isachardoublequoteopen}{\isacharparenleft}{\kern0pt}{\isasymAA}{\isacharcomma}{\kern0pt}\ {\isasymAA}\ state{\isacharparenright}{\kern0pt}\ val{\isachardoublequoteclose}\isanewline}%
\SNIP{lemma:BooleanParameter-allInstances-generic-oclIsKindOfBooleanParameter-4}{%
\ \ \isakeywordTWO{shows}\ {\isachardoublequoteopen}{\isasymtau}\ {\isasymTurnstile}\ {\isacharparenleft}{\kern0pt}{\isacharparenleft}{\kern0pt}OclAllInstances{\isacharunderscore}{\kern0pt}generic\ pre{\isacharunderscore}{\kern0pt}post\ BooleanParameter{\isacharparenright}{\kern0pt}\isanewline}%
\SNIP{lemma:BooleanParameter-allInstances-generic-oclIsKindOfBooleanParameter-5}{%
\ \ \ \ \ \ \ \ \ \ \ \ \ \ \ \ \ \ {\isacharminus}{\kern0pt}{\isachargreater}{\kern0pt}forAll\isactrlsub S\isactrlsub e\isactrlsub t{\isacharparenleft}{\kern0pt}X\ {\isacharbar}{\kern0pt}\ X\ {\isachardot}{\kern0pt}oclIsKindOf{\isacharparenleft}{\kern0pt}BooleanParameter{\isacharparenright}{\kern0pt}{\isacharparenright}{\kern0pt}{\isacharparenright}{\kern0pt}{\isachardoublequoteclose}\isadelimproof
\endisadelimproof
\isanewline}%
\SNIP{lemma:BooleanParameter-allInstances-generic-oclIsKindOfBooleanParameter-6}{%
\isadelimproof
\ \ \endisadelimproof
\isatagproof
\isakeywordONE{unfolding}\isamarkupfalse%
\ OclAllInstances{\isacharunderscore}{\kern0pt}generic{\isacharunderscore}{\kern0pt}defined{\isacharbrackleft}{\kern0pt}simplified\ OclValid{\isacharunderscore}{\kern0pt}def{\isacharbrackright}{\kern0pt}\ UML{\isacharunderscore}{\kern0pt}Set{\isachardot}{\kern0pt}OclForall{\isacharunderscore}{\kern0pt}def%
\endisatagproof
\isanewline}%
\SNIP{lemma:BooleanParameter-allInstances-generic-oclIsKindOfBooleanParameter-7}{%
\isatagproof
\ \ \isakeywordONE{unfolding}\isamarkupfalse%
\ OclValid{\isacharunderscore}{\kern0pt}def\ OclAllInstances{\isacharunderscore}{\kern0pt}generic{\isacharunderscore}{\kern0pt}def\ OclIsKindOf\isactrlsub B\isactrlsub o\isactrlsub o\isactrlsub l\isactrlsub e\isactrlsub a\isactrlsub n\isactrlsub P\isactrlsub a\isactrlsub r\isactrlsub a\isactrlsub m\isactrlsub e\isactrlsub t\isactrlsub e\isactrlsub r{\isacharunderscore}{\kern0pt}BooleanParameter%
\endisatagproof
\isanewline}%
\SNIP{lemma:BooleanParameter-allInstances-generic-oclIsKindOfBooleanParameter-8}{%
\isatagproof
\ \ \isakeywordONE{apply}\isamarkupfalse%
{\isacharparenleft}{\kern0pt}subst\ {\isacharparenleft}{\kern0pt}{\isadigit{1}}\ {\isadigit{2}}\ {\isadigit{3}}{\isacharparenright}{\kern0pt}\ Abs{\isacharunderscore}{\kern0pt}Set\isactrlsub b\isactrlsub a\isactrlsub s\isactrlsub e{\isacharunderscore}{\kern0pt}inverse{\isacharparenright}{\kern0pt}%
\endisatagproof
\isanewline}%
\SNIP{lemma:BooleanParameter-allInstances-generic-oclIsKindOfBooleanParameter-9}{%
\isatagproof
\ \ \isakeywordONE{unfolding}\isamarkupfalse%
\ bot{\isacharunderscore}{\kern0pt}option{\isacharunderscore}{\kern0pt}def%
\endisatagproof
\isanewline}%
\SNIP{lemma:BooleanParameter-allInstances-generic-oclIsKindOfBooleanParameter-10}{%
\isatagproof
\ \ \isakeywordONE{by}\isamarkupfalse%
\ simp{\isacharunderscore}{\kern0pt}all\endisatagproof
\isadelimproof
\endisadelimproof
}%
\SNIP{lemma:BrakeSystem-allInstances-at-post-oclIsKindOfBrakeSystem-0}{%
\setisabellecontext{Brake{\isacharunderscore}{\kern0pt}System}%
\isakeywordONE{lemma}\isamarkupfalse%
\ BrakeSystem{\isacharunderscore}{\kern0pt}allInstances{\isacharunderscore}{\kern0pt}at{\isacharunderscore}{\kern0pt}post{\isacharunderscore}{\kern0pt}oclIsKindOf\isactrlsub B\isactrlsub r\isactrlsub a\isactrlsub k\isactrlsub e\isactrlsub S\isactrlsub y\isactrlsub s\isactrlsub t\isactrlsub e\isactrlsub m{\isacharcolon}{\kern0pt}\isanewline}%
\SNIP{lemma:BrakeSystem-allInstances-at-post-oclIsKindOfBrakeSystem-1}{%
\ \ \isakeywordTWO{fixes}\ {\isasymtau}\ {\isacharcolon}{\kern0pt}{\isacharcolon}{\kern0pt}\ {\isachardoublequoteopen}{\isasymAA}\ st{\isachardoublequoteclose}\isanewline}%
\SNIP{lemma:BrakeSystem-allInstances-at-post-oclIsKindOfBrakeSystem-2}{%
\ \ \isakeywordTWO{shows}\ {\isachardoublequoteopen}{\isasymtau}\ {\isasymTurnstile}\ {\isacharparenleft}{\kern0pt}BrakeSystem\ {\isachardot}{\kern0pt}allInstances{\isacharparenleft}{\kern0pt}{\isacharparenright}{\kern0pt}{\isacharminus}{\kern0pt}{\isachargreater}{\kern0pt}forAll\isactrlsub S\isactrlsub e\isactrlsub t{\isacharparenleft}{\kern0pt}X\ {\isacharbar}{\kern0pt}\ X\ {\isachardot}{\kern0pt}oclIsKindOf{\isacharparenleft}{\kern0pt}BrakeSystem{\isacharparenright}{\kern0pt}{\isacharparenright}{\kern0pt}{\isacharparenright}{\kern0pt}{\isachardoublequoteclose}\isadelimproof
\endisadelimproof
\isanewline}%
\SNIP{lemma:BrakeSystem-allInstances-at-post-oclIsKindOfBrakeSystem-3}{%
\isadelimproof
\ \ \endisadelimproof
\isatagproof
\isakeywordONE{unfolding}\isamarkupfalse%
\ OclAllInstances{\isacharunderscore}{\kern0pt}at{\isacharunderscore}{\kern0pt}post{\isacharunderscore}{\kern0pt}def%
\endisatagproof
\isanewline}%
\SNIP{lemma:BrakeSystem-allInstances-at-post-oclIsKindOfBrakeSystem-4}{%
\isatagproof
\ \ \isakeywordONE{by}\isamarkupfalse%
{\isacharparenleft}{\kern0pt}rule\ BrakeSystem{\isacharunderscore}{\kern0pt}allInstances{\isacharunderscore}{\kern0pt}generic{\isacharunderscore}{\kern0pt}oclIsKindOf\isactrlsub B\isactrlsub r\isactrlsub a\isactrlsub k\isactrlsub e\isactrlsub S\isactrlsub y\isactrlsub s\isactrlsub t\isactrlsub e\isactrlsub m{\isacharparenright}{\kern0pt}\endisatagproof
\isadelimproof
\endisadelimproof
}%
\SNIP{lemma:BrakeComponent-allInstances-at-post-oclIsKindOfBrakeComponent-0}{%
\setisabellecontext{Brake{\isacharunderscore}{\kern0pt}System}%
\isakeywordONE{lemma}\isamarkupfalse%
\ BrakeComponent{\isacharunderscore}{\kern0pt}allInstances{\isacharunderscore}{\kern0pt}at{\isacharunderscore}{\kern0pt}post{\isacharunderscore}{\kern0pt}oclIsKindOf\isactrlsub B\isactrlsub r\isactrlsub a\isactrlsub k\isactrlsub e\isactrlsub C\isactrlsub o\isactrlsub m\isactrlsub p\isactrlsub o\isactrlsub n\isactrlsub e\isactrlsub n\isactrlsub t{\isacharcolon}{\kern0pt}\isanewline}%
\SNIP{lemma:BrakeComponent-allInstances-at-post-oclIsKindOfBrakeComponent-1}{%
\ \ \isakeywordTWO{fixes}\ {\isasymtau}\ {\isacharcolon}{\kern0pt}{\isacharcolon}{\kern0pt}\ {\isachardoublequoteopen}{\isasymAA}\ st{\isachardoublequoteclose}\isanewline}%
\SNIP{lemma:BrakeComponent-allInstances-at-post-oclIsKindOfBrakeComponent-2}{%
\ \ \isakeywordTWO{shows}\ {\isachardoublequoteopen}{\isasymtau}\ {\isasymTurnstile}\ {\isacharparenleft}{\kern0pt}BrakeComponent\ {\isachardot}{\kern0pt}allInstances{\isacharparenleft}{\kern0pt}{\isacharparenright}{\kern0pt}{\isacharminus}{\kern0pt}{\isachargreater}{\kern0pt}forAll\isactrlsub S\isactrlsub e\isactrlsub t{\isacharparenleft}{\kern0pt}X\ {\isacharbar}{\kern0pt}\ X\ {\isachardot}{\kern0pt}oclIsKindOf{\isacharparenleft}{\kern0pt}BrakeComponent{\isacharparenright}{\kern0pt}{\isacharparenright}{\kern0pt}{\isacharparenright}{\kern0pt}{\isachardoublequoteclose}\isadelimproof
\endisadelimproof
\isanewline}%
\SNIP{lemma:BrakeComponent-allInstances-at-post-oclIsKindOfBrakeComponent-3}{%
\isadelimproof
\ \ \endisadelimproof
\isatagproof
\isakeywordONE{unfolding}\isamarkupfalse%
\ OclAllInstances{\isacharunderscore}{\kern0pt}at{\isacharunderscore}{\kern0pt}post{\isacharunderscore}{\kern0pt}def%
\endisatagproof
\isanewline}%
\SNIP{lemma:BrakeComponent-allInstances-at-post-oclIsKindOfBrakeComponent-4}{%
\isatagproof
\ \ \isakeywordONE{by}\isamarkupfalse%
{\isacharparenleft}{\kern0pt}rule\ BrakeComponent{\isacharunderscore}{\kern0pt}allInstances{\isacharunderscore}{\kern0pt}generic{\isacharunderscore}{\kern0pt}oclIsKindOf\isactrlsub B\isactrlsub r\isactrlsub a\isactrlsub k\isactrlsub e\isactrlsub C\isactrlsub o\isactrlsub m\isactrlsub p\isactrlsub o\isactrlsub n\isactrlsub e\isactrlsub n\isactrlsub t{\isacharparenright}{\kern0pt}\endisatagproof
\isadelimproof
\endisadelimproof
}%
\SNIP{lemma:ABSSensor-allInstances-at-post-oclIsKindOfABSSensor-0}{%
\setisabellecontext{Brake{\isacharunderscore}{\kern0pt}System}%
\isakeywordONE{lemma}\isamarkupfalse%
\ ABSSensor{\isacharunderscore}{\kern0pt}allInstances{\isacharunderscore}{\kern0pt}at{\isacharunderscore}{\kern0pt}post{\isacharunderscore}{\kern0pt}oclIsKindOf\isactrlsub A\isactrlsub B\isactrlsub S\isactrlsub S\isactrlsub e\isactrlsub n\isactrlsub s\isactrlsub o\isactrlsub r{\isacharcolon}{\kern0pt}\isanewline}%
\SNIP{lemma:ABSSensor-allInstances-at-post-oclIsKindOfABSSensor-1}{%
\ \ \isakeywordTWO{fixes}\ {\isasymtau}\ {\isacharcolon}{\kern0pt}{\isacharcolon}{\kern0pt}\ {\isachardoublequoteopen}{\isasymAA}\ st{\isachardoublequoteclose}\isanewline}%
\SNIP{lemma:ABSSensor-allInstances-at-post-oclIsKindOfABSSensor-2}{%
\ \ \isakeywordTWO{shows}\ {\isachardoublequoteopen}{\isasymtau}\ {\isasymTurnstile}\ {\isacharparenleft}{\kern0pt}ABSSensor\ {\isachardot}{\kern0pt}allInstances{\isacharparenleft}{\kern0pt}{\isacharparenright}{\kern0pt}{\isacharminus}{\kern0pt}{\isachargreater}{\kern0pt}forAll\isactrlsub S\isactrlsub e\isactrlsub t{\isacharparenleft}{\kern0pt}X\ {\isacharbar}{\kern0pt}\ X\ {\isachardot}{\kern0pt}oclIsKindOf{\isacharparenleft}{\kern0pt}ABSSensor{\isacharparenright}{\kern0pt}{\isacharparenright}{\kern0pt}{\isacharparenright}{\kern0pt}{\isachardoublequoteclose}\isadelimproof
\endisadelimproof
\isanewline}%
\SNIP{lemma:ABSSensor-allInstances-at-post-oclIsKindOfABSSensor-3}{%
\isadelimproof
\ \ \endisadelimproof
\isatagproof
\isakeywordONE{unfolding}\isamarkupfalse%
\ OclAllInstances{\isacharunderscore}{\kern0pt}at{\isacharunderscore}{\kern0pt}post{\isacharunderscore}{\kern0pt}def%
\endisatagproof
\isanewline}%
\SNIP{lemma:ABSSensor-allInstances-at-post-oclIsKindOfABSSensor-4}{%
\isatagproof
\ \ \isakeywordONE{by}\isamarkupfalse%
{\isacharparenleft}{\kern0pt}rule\ ABSSensor{\isacharunderscore}{\kern0pt}allInstances{\isacharunderscore}{\kern0pt}generic{\isacharunderscore}{\kern0pt}oclIsKindOf\isactrlsub A\isactrlsub B\isactrlsub S\isactrlsub S\isactrlsub e\isactrlsub n\isactrlsub s\isactrlsub o\isactrlsub r{\isacharparenright}{\kern0pt}\endisatagproof
\isadelimproof
\endisadelimproof
}%
\SNIP{lemma:BrakeCaliper-allInstances-at-post-oclIsKindOfBrakeCaliper-0}{%
\setisabellecontext{Brake{\isacharunderscore}{\kern0pt}System}%
\isakeywordONE{lemma}\isamarkupfalse%
\ BrakeCaliper{\isacharunderscore}{\kern0pt}allInstances{\isacharunderscore}{\kern0pt}at{\isacharunderscore}{\kern0pt}post{\isacharunderscore}{\kern0pt}oclIsKindOf\isactrlsub B\isactrlsub r\isactrlsub a\isactrlsub k\isactrlsub e\isactrlsub C\isactrlsub a\isactrlsub l\isactrlsub i\isactrlsub p\isactrlsub e\isactrlsub r{\isacharcolon}{\kern0pt}\isanewline}%
\SNIP{lemma:BrakeCaliper-allInstances-at-post-oclIsKindOfBrakeCaliper-1}{%
\ \ \isakeywordTWO{fixes}\ {\isasymtau}\ {\isacharcolon}{\kern0pt}{\isacharcolon}{\kern0pt}\ {\isachardoublequoteopen}{\isasymAA}\ st{\isachardoublequoteclose}\isanewline}%
\SNIP{lemma:BrakeCaliper-allInstances-at-post-oclIsKindOfBrakeCaliper-2}{%
\ \ \isakeywordTWO{shows}\ {\isachardoublequoteopen}{\isasymtau}\ {\isasymTurnstile}\ {\isacharparenleft}{\kern0pt}BrakeCaliper\ {\isachardot}{\kern0pt}allInstances{\isacharparenleft}{\kern0pt}{\isacharparenright}{\kern0pt}{\isacharminus}{\kern0pt}{\isachargreater}{\kern0pt}forAll\isactrlsub S\isactrlsub e\isactrlsub t{\isacharparenleft}{\kern0pt}X\ {\isacharbar}{\kern0pt}\ X\ {\isachardot}{\kern0pt}oclIsKindOf{\isacharparenleft}{\kern0pt}BrakeCaliper{\isacharparenright}{\kern0pt}{\isacharparenright}{\kern0pt}{\isacharparenright}{\kern0pt}{\isachardoublequoteclose}\isadelimproof
\endisadelimproof
\isanewline}%
\SNIP{lemma:BrakeCaliper-allInstances-at-post-oclIsKindOfBrakeCaliper-3}{%
\isadelimproof
\ \ \endisadelimproof
\isatagproof
\isakeywordONE{unfolding}\isamarkupfalse%
\ OclAllInstances{\isacharunderscore}{\kern0pt}at{\isacharunderscore}{\kern0pt}post{\isacharunderscore}{\kern0pt}def%
\endisatagproof
\isanewline}%
\SNIP{lemma:BrakeCaliper-allInstances-at-post-oclIsKindOfBrakeCaliper-4}{%
\isatagproof
\ \ \isakeywordONE{by}\isamarkupfalse%
{\isacharparenleft}{\kern0pt}rule\ BrakeCaliper{\isacharunderscore}{\kern0pt}allInstances{\isacharunderscore}{\kern0pt}generic{\isacharunderscore}{\kern0pt}oclIsKindOf\isactrlsub B\isactrlsub r\isactrlsub a\isactrlsub k\isactrlsub e\isactrlsub C\isactrlsub a\isactrlsub l\isactrlsub i\isactrlsub p\isactrlsub e\isactrlsub r{\isacharparenright}{\kern0pt}\endisatagproof
\isadelimproof
\endisadelimproof
}%
\SNIP{lemma:BrakeHose-allInstances-at-post-oclIsKindOfBrakeHose-0}{%
\setisabellecontext{Brake{\isacharunderscore}{\kern0pt}System}%
\isakeywordONE{lemma}\isamarkupfalse%
\ BrakeHose{\isacharunderscore}{\kern0pt}allInstances{\isacharunderscore}{\kern0pt}at{\isacharunderscore}{\kern0pt}post{\isacharunderscore}{\kern0pt}oclIsKindOf\isactrlsub B\isactrlsub r\isactrlsub a\isactrlsub k\isactrlsub e\isactrlsub H\isactrlsub o\isactrlsub s\isactrlsub e{\isacharcolon}{\kern0pt}\isanewline}%
\SNIP{lemma:BrakeHose-allInstances-at-post-oclIsKindOfBrakeHose-1}{%
\ \ \isakeywordTWO{fixes}\ {\isasymtau}\ {\isacharcolon}{\kern0pt}{\isacharcolon}{\kern0pt}\ {\isachardoublequoteopen}{\isasymAA}\ st{\isachardoublequoteclose}\isanewline}%
\SNIP{lemma:BrakeHose-allInstances-at-post-oclIsKindOfBrakeHose-2}{%
\ \ \isakeywordTWO{shows}\ {\isachardoublequoteopen}{\isasymtau}\ {\isasymTurnstile}\ {\isacharparenleft}{\kern0pt}BrakeHose\ {\isachardot}{\kern0pt}allInstances{\isacharparenleft}{\kern0pt}{\isacharparenright}{\kern0pt}{\isacharminus}{\kern0pt}{\isachargreater}{\kern0pt}forAll\isactrlsub S\isactrlsub e\isactrlsub t{\isacharparenleft}{\kern0pt}X\ {\isacharbar}{\kern0pt}\ X\ {\isachardot}{\kern0pt}oclIsKindOf{\isacharparenleft}{\kern0pt}BrakeHose{\isacharparenright}{\kern0pt}{\isacharparenright}{\kern0pt}{\isacharparenright}{\kern0pt}{\isachardoublequoteclose}\isadelimproof
\endisadelimproof
\isanewline}%
\SNIP{lemma:BrakeHose-allInstances-at-post-oclIsKindOfBrakeHose-3}{%
\isadelimproof
\ \ \endisadelimproof
\isatagproof
\isakeywordONE{unfolding}\isamarkupfalse%
\ OclAllInstances{\isacharunderscore}{\kern0pt}at{\isacharunderscore}{\kern0pt}post{\isacharunderscore}{\kern0pt}def%
\endisatagproof
\isanewline}%
\SNIP{lemma:BrakeHose-allInstances-at-post-oclIsKindOfBrakeHose-4}{%
\isatagproof
\ \ \isakeywordONE{by}\isamarkupfalse%
{\isacharparenleft}{\kern0pt}rule\ BrakeHose{\isacharunderscore}{\kern0pt}allInstances{\isacharunderscore}{\kern0pt}generic{\isacharunderscore}{\kern0pt}oclIsKindOf\isactrlsub B\isactrlsub r\isactrlsub a\isactrlsub k\isactrlsub e\isactrlsub H\isactrlsub o\isactrlsub s\isactrlsub e{\isacharparenright}{\kern0pt}\endisatagproof
\isadelimproof
\endisadelimproof
}%
\SNIP{lemma:BrakeDisk-allInstances-at-post-oclIsKindOfBrakeDisk-0}{%
\setisabellecontext{Brake{\isacharunderscore}{\kern0pt}System}%
\isakeywordONE{lemma}\isamarkupfalse%
\ BrakeDisk{\isacharunderscore}{\kern0pt}allInstances{\isacharunderscore}{\kern0pt}at{\isacharunderscore}{\kern0pt}post{\isacharunderscore}{\kern0pt}oclIsKindOf\isactrlsub B\isactrlsub r\isactrlsub a\isactrlsub k\isactrlsub e\isactrlsub D\isactrlsub i\isactrlsub s\isactrlsub k{\isacharcolon}{\kern0pt}\isanewline}%
\SNIP{lemma:BrakeDisk-allInstances-at-post-oclIsKindOfBrakeDisk-1}{%
\ \ \isakeywordTWO{fixes}\ {\isasymtau}\ {\isacharcolon}{\kern0pt}{\isacharcolon}{\kern0pt}\ {\isachardoublequoteopen}{\isasymAA}\ st{\isachardoublequoteclose}\isanewline}%
\SNIP{lemma:BrakeDisk-allInstances-at-post-oclIsKindOfBrakeDisk-2}{%
\ \ \isakeywordTWO{shows}\ {\isachardoublequoteopen}{\isasymtau}\ {\isasymTurnstile}\ {\isacharparenleft}{\kern0pt}BrakeDisk\ {\isachardot}{\kern0pt}allInstances{\isacharparenleft}{\kern0pt}{\isacharparenright}{\kern0pt}{\isacharminus}{\kern0pt}{\isachargreater}{\kern0pt}forAll\isactrlsub S\isactrlsub e\isactrlsub t{\isacharparenleft}{\kern0pt}X\ {\isacharbar}{\kern0pt}\ X\ {\isachardot}{\kern0pt}oclIsKindOf{\isacharparenleft}{\kern0pt}BrakeDisk{\isacharparenright}{\kern0pt}{\isacharparenright}{\kern0pt}{\isacharparenright}{\kern0pt}{\isachardoublequoteclose}\isadelimproof
\endisadelimproof
\isanewline}%
\SNIP{lemma:BrakeDisk-allInstances-at-post-oclIsKindOfBrakeDisk-3}{%
\isadelimproof
\ \ \endisadelimproof
\isatagproof
\isakeywordONE{unfolding}\isamarkupfalse%
\ OclAllInstances{\isacharunderscore}{\kern0pt}at{\isacharunderscore}{\kern0pt}post{\isacharunderscore}{\kern0pt}def%
\endisatagproof
\isanewline}%
\SNIP{lemma:BrakeDisk-allInstances-at-post-oclIsKindOfBrakeDisk-4}{%
\isatagproof
\ \ \isakeywordONE{by}\isamarkupfalse%
{\isacharparenleft}{\kern0pt}rule\ BrakeDisk{\isacharunderscore}{\kern0pt}allInstances{\isacharunderscore}{\kern0pt}generic{\isacharunderscore}{\kern0pt}oclIsKindOf\isactrlsub B\isactrlsub r\isactrlsub a\isactrlsub k\isactrlsub e\isactrlsub D\isactrlsub i\isactrlsub s\isactrlsub k{\isacharparenright}{\kern0pt}\endisatagproof
\isadelimproof
\endisadelimproof
}%
\SNIP{lemma:BrakePad-allInstances-at-post-oclIsKindOfBrakePad-0}{%
\setisabellecontext{Brake{\isacharunderscore}{\kern0pt}System}%
\isakeywordONE{lemma}\isamarkupfalse%
\ BrakePad{\isacharunderscore}{\kern0pt}allInstances{\isacharunderscore}{\kern0pt}at{\isacharunderscore}{\kern0pt}post{\isacharunderscore}{\kern0pt}oclIsKindOf\isactrlsub B\isactrlsub r\isactrlsub a\isactrlsub k\isactrlsub e\isactrlsub P\isactrlsub a\isactrlsub d{\isacharcolon}{\kern0pt}\isanewline}%
\SNIP{lemma:BrakePad-allInstances-at-post-oclIsKindOfBrakePad-1}{%
\ \ \isakeywordTWO{fixes}\ {\isasymtau}\ {\isacharcolon}{\kern0pt}{\isacharcolon}{\kern0pt}\ {\isachardoublequoteopen}{\isasymAA}\ st{\isachardoublequoteclose}\isanewline}%
\SNIP{lemma:BrakePad-allInstances-at-post-oclIsKindOfBrakePad-2}{%
\ \ \isakeywordTWO{shows}\ {\isachardoublequoteopen}{\isasymtau}\ {\isasymTurnstile}\ {\isacharparenleft}{\kern0pt}BrakePad\ {\isachardot}{\kern0pt}allInstances{\isacharparenleft}{\kern0pt}{\isacharparenright}{\kern0pt}{\isacharminus}{\kern0pt}{\isachargreater}{\kern0pt}forAll\isactrlsub S\isactrlsub e\isactrlsub t{\isacharparenleft}{\kern0pt}X\ {\isacharbar}{\kern0pt}\ X\ {\isachardot}{\kern0pt}oclIsKindOf{\isacharparenleft}{\kern0pt}BrakePad{\isacharparenright}{\kern0pt}{\isacharparenright}{\kern0pt}{\isacharparenright}{\kern0pt}{\isachardoublequoteclose}\isadelimproof
\endisadelimproof
\isanewline}%
\SNIP{lemma:BrakePad-allInstances-at-post-oclIsKindOfBrakePad-3}{%
\isadelimproof
\ \ \endisadelimproof
\isatagproof
\isakeywordONE{unfolding}\isamarkupfalse%
\ OclAllInstances{\isacharunderscore}{\kern0pt}at{\isacharunderscore}{\kern0pt}post{\isacharunderscore}{\kern0pt}def%
\endisatagproof
\isanewline}%
\SNIP{lemma:BrakePad-allInstances-at-post-oclIsKindOfBrakePad-4}{%
\isatagproof
\ \ \isakeywordONE{by}\isamarkupfalse%
{\isacharparenleft}{\kern0pt}rule\ BrakePad{\isacharunderscore}{\kern0pt}allInstances{\isacharunderscore}{\kern0pt}generic{\isacharunderscore}{\kern0pt}oclIsKindOf\isactrlsub B\isactrlsub r\isactrlsub a\isactrlsub k\isactrlsub e\isactrlsub P\isactrlsub a\isactrlsub d{\isacharparenright}{\kern0pt}\endisatagproof
\isadelimproof
\endisadelimproof
}%
\SNIP{lemma:CAD-Model-allInstances-at-post-oclIsKindOfCAD-Model-0}{%
\setisabellecontext{Brake{\isacharunderscore}{\kern0pt}System}%
\isakeywordONE{lemma}\isamarkupfalse%
\ CAD{\isacharunderscore}{\kern0pt}Model{\isacharunderscore}{\kern0pt}allInstances{\isacharunderscore}{\kern0pt}at{\isacharunderscore}{\kern0pt}post{\isacharunderscore}{\kern0pt}oclIsKindOf\isactrlsub C\isactrlsub A\isactrlsub D\isactrlsub {\isacharunderscore}{\kern0pt}\isactrlsub M\isactrlsub o\isactrlsub d\isactrlsub e\isactrlsub l{\isacharcolon}{\kern0pt}\isanewline}%
\SNIP{lemma:CAD-Model-allInstances-at-post-oclIsKindOfCAD-Model-1}{%
\ \ \isakeywordTWO{fixes}\ {\isasymtau}\ {\isacharcolon}{\kern0pt}{\isacharcolon}{\kern0pt}\ {\isachardoublequoteopen}{\isasymAA}\ st{\isachardoublequoteclose}\isanewline}%
\SNIP{lemma:CAD-Model-allInstances-at-post-oclIsKindOfCAD-Model-2}{%
\ \ \isakeywordTWO{shows}\ {\isachardoublequoteopen}{\isasymtau}\ {\isasymTurnstile}\ {\isacharparenleft}{\kern0pt}CAD{\isacharunderscore}{\kern0pt}Model\ {\isachardot}{\kern0pt}allInstances{\isacharparenleft}{\kern0pt}{\isacharparenright}{\kern0pt}{\isacharminus}{\kern0pt}{\isachargreater}{\kern0pt}forAll\isactrlsub S\isactrlsub e\isactrlsub t{\isacharparenleft}{\kern0pt}X\ {\isacharbar}{\kern0pt}\ X\ {\isachardot}{\kern0pt}oclIsKindOf{\isacharparenleft}{\kern0pt}CAD{\isacharunderscore}{\kern0pt}Model{\isacharparenright}{\kern0pt}{\isacharparenright}{\kern0pt}{\isacharparenright}{\kern0pt}{\isachardoublequoteclose}\isadelimproof
\endisadelimproof
\isanewline}%
\SNIP{lemma:CAD-Model-allInstances-at-post-oclIsKindOfCAD-Model-3}{%
\isadelimproof
\ \ \endisadelimproof
\isatagproof
\isakeywordONE{unfolding}\isamarkupfalse%
\ OclAllInstances{\isacharunderscore}{\kern0pt}at{\isacharunderscore}{\kern0pt}post{\isacharunderscore}{\kern0pt}def%
\endisatagproof
\isanewline}%
\SNIP{lemma:CAD-Model-allInstances-at-post-oclIsKindOfCAD-Model-4}{%
\isatagproof
\ \ \isakeywordONE{by}\isamarkupfalse%
{\isacharparenleft}{\kern0pt}rule\ CAD{\isacharunderscore}{\kern0pt}Model{\isacharunderscore}{\kern0pt}allInstances{\isacharunderscore}{\kern0pt}generic{\isacharunderscore}{\kern0pt}oclIsKindOf\isactrlsub C\isactrlsub A\isactrlsub D\isactrlsub {\isacharunderscore}{\kern0pt}\isactrlsub M\isactrlsub o\isactrlsub d\isactrlsub e\isactrlsub l{\isacharparenright}{\kern0pt}\endisatagproof
\isadelimproof
\endisadelimproof
}%
\SNIP{lemma:Namespace-allInstances-at-post-oclIsKindOfNamespace-0}{%
\setisabellecontext{Brake{\isacharunderscore}{\kern0pt}System}%
\isakeywordONE{lemma}\isamarkupfalse%
\ Namespace{\isacharunderscore}{\kern0pt}allInstances{\isacharunderscore}{\kern0pt}at{\isacharunderscore}{\kern0pt}post{\isacharunderscore}{\kern0pt}oclIsKindOf\isactrlsub N\isactrlsub a\isactrlsub m\isactrlsub e\isactrlsub s\isactrlsub p\isactrlsub a\isactrlsub c\isactrlsub e{\isacharcolon}{\kern0pt}\isanewline}%
\SNIP{lemma:Namespace-allInstances-at-post-oclIsKindOfNamespace-1}{%
\ \ \isakeywordTWO{fixes}\ {\isasymtau}\ {\isacharcolon}{\kern0pt}{\isacharcolon}{\kern0pt}\ {\isachardoublequoteopen}{\isasymAA}\ st{\isachardoublequoteclose}\isanewline}%
\SNIP{lemma:Namespace-allInstances-at-post-oclIsKindOfNamespace-2}{%
\ \ \isakeywordTWO{shows}\ {\isachardoublequoteopen}{\isasymtau}\ {\isasymTurnstile}\ {\isacharparenleft}{\kern0pt}Namespace\ {\isachardot}{\kern0pt}allInstances{\isacharparenleft}{\kern0pt}{\isacharparenright}{\kern0pt}{\isacharminus}{\kern0pt}{\isachargreater}{\kern0pt}forAll\isactrlsub S\isactrlsub e\isactrlsub t{\isacharparenleft}{\kern0pt}X\ {\isacharbar}{\kern0pt}\ X\ {\isachardot}{\kern0pt}oclIsKindOf{\isacharparenleft}{\kern0pt}Namespace{\isacharparenright}{\kern0pt}{\isacharparenright}{\kern0pt}{\isacharparenright}{\kern0pt}{\isachardoublequoteclose}\isadelimproof
\endisadelimproof
\isanewline}%
\SNIP{lemma:Namespace-allInstances-at-post-oclIsKindOfNamespace-3}{%
\isadelimproof
\ \ \endisadelimproof
\isatagproof
\isakeywordONE{unfolding}\isamarkupfalse%
\ OclAllInstances{\isacharunderscore}{\kern0pt}at{\isacharunderscore}{\kern0pt}post{\isacharunderscore}{\kern0pt}def%
\endisatagproof
\isanewline}%
\SNIP{lemma:Namespace-allInstances-at-post-oclIsKindOfNamespace-4}{%
\isatagproof
\ \ \isakeywordONE{by}\isamarkupfalse%
{\isacharparenleft}{\kern0pt}rule\ Namespace{\isacharunderscore}{\kern0pt}allInstances{\isacharunderscore}{\kern0pt}generic{\isacharunderscore}{\kern0pt}oclIsKindOf\isactrlsub N\isactrlsub a\isactrlsub m\isactrlsub e\isactrlsub s\isactrlsub p\isactrlsub a\isactrlsub c\isactrlsub e{\isacharparenright}{\kern0pt}\endisatagproof
\isadelimproof
\endisadelimproof
}%
\SNIP{lemma:Parameter-allInstances-at-post-oclIsKindOfParameter-0}{%
\setisabellecontext{Brake{\isacharunderscore}{\kern0pt}System}%
\isakeywordONE{lemma}\isamarkupfalse%
\ Parameter{\isacharunderscore}{\kern0pt}allInstances{\isacharunderscore}{\kern0pt}at{\isacharunderscore}{\kern0pt}post{\isacharunderscore}{\kern0pt}oclIsKindOf\isactrlsub P\isactrlsub a\isactrlsub r\isactrlsub a\isactrlsub m\isactrlsub e\isactrlsub t\isactrlsub e\isactrlsub r{\isacharcolon}{\kern0pt}\isanewline}%
\SNIP{lemma:Parameter-allInstances-at-post-oclIsKindOfParameter-1}{%
\ \ \isakeywordTWO{fixes}\ {\isasymtau}\ {\isacharcolon}{\kern0pt}{\isacharcolon}{\kern0pt}\ {\isachardoublequoteopen}{\isasymAA}\ st{\isachardoublequoteclose}\isanewline}%
\SNIP{lemma:Parameter-allInstances-at-post-oclIsKindOfParameter-2}{%
\ \ \isakeywordTWO{shows}\ {\isachardoublequoteopen}{\isasymtau}\ {\isasymTurnstile}\ {\isacharparenleft}{\kern0pt}Parameter\ {\isachardot}{\kern0pt}allInstances{\isacharparenleft}{\kern0pt}{\isacharparenright}{\kern0pt}{\isacharminus}{\kern0pt}{\isachargreater}{\kern0pt}forAll\isactrlsub S\isactrlsub e\isactrlsub t{\isacharparenleft}{\kern0pt}X\ {\isacharbar}{\kern0pt}\ X\ {\isachardot}{\kern0pt}oclIsKindOf{\isacharparenleft}{\kern0pt}Parameter{\isacharparenright}{\kern0pt}{\isacharparenright}{\kern0pt}{\isacharparenright}{\kern0pt}{\isachardoublequoteclose}\isadelimproof
\endisadelimproof
\isanewline}%
\SNIP{lemma:Parameter-allInstances-at-post-oclIsKindOfParameter-3}{%
\isadelimproof
\ \ \endisadelimproof
\isatagproof
\isakeywordONE{unfolding}\isamarkupfalse%
\ OclAllInstances{\isacharunderscore}{\kern0pt}at{\isacharunderscore}{\kern0pt}post{\isacharunderscore}{\kern0pt}def%
\endisatagproof
\isanewline}%
\SNIP{lemma:Parameter-allInstances-at-post-oclIsKindOfParameter-4}{%
\isatagproof
\ \ \isakeywordONE{by}\isamarkupfalse%
{\isacharparenleft}{\kern0pt}rule\ Parameter{\isacharunderscore}{\kern0pt}allInstances{\isacharunderscore}{\kern0pt}generic{\isacharunderscore}{\kern0pt}oclIsKindOf\isactrlsub P\isactrlsub a\isactrlsub r\isactrlsub a\isactrlsub m\isactrlsub e\isactrlsub t\isactrlsub e\isactrlsub r{\isacharparenright}{\kern0pt}\endisatagproof
\isadelimproof
\endisadelimproof
}%
\SNIP{lemma:NumericParameter-allInstances-at-post-oclIsKindOfNumericParameter-0}{%
\setisabellecontext{Brake{\isacharunderscore}{\kern0pt}System}%
\isakeywordONE{lemma}\isamarkupfalse%
\ NumericParameter{\isacharunderscore}{\kern0pt}allInstances{\isacharunderscore}{\kern0pt}at{\isacharunderscore}{\kern0pt}post{\isacharunderscore}{\kern0pt}oclIsKindOf\isactrlsub N\isactrlsub u\isactrlsub m\isactrlsub e\isactrlsub r\isactrlsub i\isactrlsub c\isactrlsub P\isactrlsub a\isactrlsub r\isactrlsub a\isactrlsub m\isactrlsub e\isactrlsub t\isactrlsub e\isactrlsub r{\isacharcolon}{\kern0pt}\isanewline}%
\SNIP{lemma:NumericParameter-allInstances-at-post-oclIsKindOfNumericParameter-1}{%
\ \ \isakeywordTWO{fixes}\ {\isasymtau}\ {\isacharcolon}{\kern0pt}{\isacharcolon}{\kern0pt}\ {\isachardoublequoteopen}{\isasymAA}\ st{\isachardoublequoteclose}\isanewline}%
\SNIP{lemma:NumericParameter-allInstances-at-post-oclIsKindOfNumericParameter-2}{%
\ \ \isakeywordTWO{shows}\ {\isachardoublequoteopen}{\isasymtau}\ {\isasymTurnstile}\ {\isacharparenleft}{\kern0pt}NumericParameter\ {\isachardot}{\kern0pt}allInstances{\isacharparenleft}{\kern0pt}{\isacharparenright}{\kern0pt}{\isacharminus}{\kern0pt}{\isachargreater}{\kern0pt}forAll\isactrlsub S\isactrlsub e\isactrlsub t{\isacharparenleft}{\kern0pt}X\ {\isacharbar}{\kern0pt}\ X\ {\isachardot}{\kern0pt}oclIsKindOf{\isacharparenleft}{\kern0pt}NumericParameter{\isacharparenright}{\kern0pt}{\isacharparenright}{\kern0pt}{\isacharparenright}{\kern0pt}{\isachardoublequoteclose}\isadelimproof
\endisadelimproof
\isanewline}%
\SNIP{lemma:NumericParameter-allInstances-at-post-oclIsKindOfNumericParameter-3}{%
\isadelimproof
\ \ \endisadelimproof
\isatagproof
\isakeywordONE{unfolding}\isamarkupfalse%
\ OclAllInstances{\isacharunderscore}{\kern0pt}at{\isacharunderscore}{\kern0pt}post{\isacharunderscore}{\kern0pt}def%
\endisatagproof
\isanewline}%
\SNIP{lemma:NumericParameter-allInstances-at-post-oclIsKindOfNumericParameter-4}{%
\isatagproof
\ \ \isakeywordONE{by}\isamarkupfalse%
{\isacharparenleft}{\kern0pt}rule\ NumericParameter{\isacharunderscore}{\kern0pt}allInstances{\isacharunderscore}{\kern0pt}generic{\isacharunderscore}{\kern0pt}oclIsKindOf\isactrlsub N\isactrlsub u\isactrlsub m\isactrlsub e\isactrlsub r\isactrlsub i\isactrlsub c\isactrlsub P\isactrlsub a\isactrlsub r\isactrlsub a\isactrlsub m\isactrlsub e\isactrlsub t\isactrlsub e\isactrlsub r{\isacharparenright}{\kern0pt}\endisatagproof
\isadelimproof
\endisadelimproof
}%
\SNIP{lemma:StringParameter-allInstances-at-post-oclIsKindOfStringParameter-0}{%
\setisabellecontext{Brake{\isacharunderscore}{\kern0pt}System}%
\isakeywordONE{lemma}\isamarkupfalse%
\ StringParameter{\isacharunderscore}{\kern0pt}allInstances{\isacharunderscore}{\kern0pt}at{\isacharunderscore}{\kern0pt}post{\isacharunderscore}{\kern0pt}oclIsKindOf\isactrlsub S\isactrlsub t\isactrlsub r\isactrlsub i\isactrlsub n\isactrlsub g\isactrlsub P\isactrlsub a\isactrlsub r\isactrlsub a\isactrlsub m\isactrlsub e\isactrlsub t\isactrlsub e\isactrlsub r{\isacharcolon}{\kern0pt}\isanewline}%
\SNIP{lemma:StringParameter-allInstances-at-post-oclIsKindOfStringParameter-1}{%
\ \ \isakeywordTWO{fixes}\ {\isasymtau}\ {\isacharcolon}{\kern0pt}{\isacharcolon}{\kern0pt}\ {\isachardoublequoteopen}{\isasymAA}\ st{\isachardoublequoteclose}\isanewline}%
\SNIP{lemma:StringParameter-allInstances-at-post-oclIsKindOfStringParameter-2}{%
\ \ \isakeywordTWO{shows}\ {\isachardoublequoteopen}{\isasymtau}\ {\isasymTurnstile}\ {\isacharparenleft}{\kern0pt}StringParameter\ {\isachardot}{\kern0pt}allInstances{\isacharparenleft}{\kern0pt}{\isacharparenright}{\kern0pt}{\isacharminus}{\kern0pt}{\isachargreater}{\kern0pt}forAll\isactrlsub S\isactrlsub e\isactrlsub t{\isacharparenleft}{\kern0pt}X\ {\isacharbar}{\kern0pt}\ X\ {\isachardot}{\kern0pt}oclIsKindOf{\isacharparenleft}{\kern0pt}StringParameter{\isacharparenright}{\kern0pt}{\isacharparenright}{\kern0pt}{\isacharparenright}{\kern0pt}{\isachardoublequoteclose}\isadelimproof
\endisadelimproof
\isanewline}%
\SNIP{lemma:StringParameter-allInstances-at-post-oclIsKindOfStringParameter-3}{%
\isadelimproof
\ \ \endisadelimproof
\isatagproof
\isakeywordONE{unfolding}\isamarkupfalse%
\ OclAllInstances{\isacharunderscore}{\kern0pt}at{\isacharunderscore}{\kern0pt}post{\isacharunderscore}{\kern0pt}def%
\endisatagproof
\isanewline}%
\SNIP{lemma:StringParameter-allInstances-at-post-oclIsKindOfStringParameter-4}{%
\isatagproof
\ \ \isakeywordONE{by}\isamarkupfalse%
{\isacharparenleft}{\kern0pt}rule\ StringParameter{\isacharunderscore}{\kern0pt}allInstances{\isacharunderscore}{\kern0pt}generic{\isacharunderscore}{\kern0pt}oclIsKindOf\isactrlsub S\isactrlsub t\isactrlsub r\isactrlsub i\isactrlsub n\isactrlsub g\isactrlsub P\isactrlsub a\isactrlsub r\isactrlsub a\isactrlsub m\isactrlsub e\isactrlsub t\isactrlsub e\isactrlsub r{\isacharparenright}{\kern0pt}\endisatagproof
\isadelimproof
\endisadelimproof
}%
\SNIP{lemma:BooleanParameter-allInstances-at-post-oclIsKindOfBooleanParameter-0}{%
\setisabellecontext{Brake{\isacharunderscore}{\kern0pt}System}%
\isakeywordONE{lemma}\isamarkupfalse%
\ BooleanParameter{\isacharunderscore}{\kern0pt}allInstances{\isacharunderscore}{\kern0pt}at{\isacharunderscore}{\kern0pt}post{\isacharunderscore}{\kern0pt}oclIsKindOf\isactrlsub B\isactrlsub o\isactrlsub o\isactrlsub l\isactrlsub e\isactrlsub a\isactrlsub n\isactrlsub P\isactrlsub a\isactrlsub r\isactrlsub a\isactrlsub m\isactrlsub e\isactrlsub t\isactrlsub e\isactrlsub r{\isacharcolon}{\kern0pt}\isanewline}%
\SNIP{lemma:BooleanParameter-allInstances-at-post-oclIsKindOfBooleanParameter-1}{%
\ \ \isakeywordTWO{fixes}\ {\isasymtau}\ {\isacharcolon}{\kern0pt}{\isacharcolon}{\kern0pt}\ {\isachardoublequoteopen}{\isasymAA}\ st{\isachardoublequoteclose}\isanewline}%
\SNIP{lemma:BooleanParameter-allInstances-at-post-oclIsKindOfBooleanParameter-2}{%
\ \ \isakeywordTWO{shows}\ {\isachardoublequoteopen}{\isasymtau}\ {\isasymTurnstile}\ {\isacharparenleft}{\kern0pt}BooleanParameter\ {\isachardot}{\kern0pt}allInstances{\isacharparenleft}{\kern0pt}{\isacharparenright}{\kern0pt}{\isacharminus}{\kern0pt}{\isachargreater}{\kern0pt}forAll\isactrlsub S\isactrlsub e\isactrlsub t{\isacharparenleft}{\kern0pt}X\ {\isacharbar}{\kern0pt}\ X\ {\isachardot}{\kern0pt}oclIsKindOf{\isacharparenleft}{\kern0pt}BooleanParameter{\isacharparenright}{\kern0pt}{\isacharparenright}{\kern0pt}{\isacharparenright}{\kern0pt}{\isachardoublequoteclose}\isadelimproof
\endisadelimproof
\isanewline}%
\SNIP{lemma:BooleanParameter-allInstances-at-post-oclIsKindOfBooleanParameter-3}{%
\isadelimproof
\ \ \endisadelimproof
\isatagproof
\isakeywordONE{unfolding}\isamarkupfalse%
\ OclAllInstances{\isacharunderscore}{\kern0pt}at{\isacharunderscore}{\kern0pt}post{\isacharunderscore}{\kern0pt}def%
\endisatagproof
\isanewline}%
\SNIP{lemma:BooleanParameter-allInstances-at-post-oclIsKindOfBooleanParameter-4}{%
\isatagproof
\ \ \isakeywordONE{by}\isamarkupfalse%
{\isacharparenleft}{\kern0pt}rule\ BooleanParameter{\isacharunderscore}{\kern0pt}allInstances{\isacharunderscore}{\kern0pt}generic{\isacharunderscore}{\kern0pt}oclIsKindOf\isactrlsub B\isactrlsub o\isactrlsub o\isactrlsub l\isactrlsub e\isactrlsub a\isactrlsub n\isactrlsub P\isactrlsub a\isactrlsub r\isactrlsub a\isactrlsub m\isactrlsub e\isactrlsub t\isactrlsub e\isactrlsub r{\isacharparenright}{\kern0pt}\endisatagproof
\isadelimproof
\endisadelimproof
}%
\SNIP{lemma:BrakeSystem-allInstances-at-pre-oclIsKindOfBrakeSystem-0}{%
\setisabellecontext{Brake{\isacharunderscore}{\kern0pt}System}%
\isakeywordONE{lemma}\isamarkupfalse%
\ BrakeSystem{\isacharunderscore}{\kern0pt}allInstances{\isacharunderscore}{\kern0pt}at{\isacharunderscore}{\kern0pt}pre{\isacharunderscore}{\kern0pt}oclIsKindOf\isactrlsub B\isactrlsub r\isactrlsub a\isactrlsub k\isactrlsub e\isactrlsub S\isactrlsub y\isactrlsub s\isactrlsub t\isactrlsub e\isactrlsub m{\isacharcolon}{\kern0pt}\isanewline}%
\SNIP{lemma:BrakeSystem-allInstances-at-pre-oclIsKindOfBrakeSystem-1}{%
\ \ \isakeywordTWO{fixes}\ {\isasymtau}\ {\isacharcolon}{\kern0pt}{\isacharcolon}{\kern0pt}\ {\isachardoublequoteopen}{\isasymAA}\ st{\isachardoublequoteclose}\isanewline}%
\SNIP{lemma:BrakeSystem-allInstances-at-pre-oclIsKindOfBrakeSystem-2}{%
\ \ \isakeywordTWO{shows}\ {\isachardoublequoteopen}{\isasymtau}\ {\isasymTurnstile}\ {\isacharparenleft}{\kern0pt}BrakeSystem\ {\isachardot}{\kern0pt}allInstances{\isacharat}{\kern0pt}pre{\isacharparenleft}{\kern0pt}{\isacharparenright}{\kern0pt}{\isacharminus}{\kern0pt}{\isachargreater}{\kern0pt}forAll\isactrlsub S\isactrlsub e\isactrlsub t{\isacharparenleft}{\kern0pt}X\ {\isacharbar}{\kern0pt}\ X\ {\isachardot}{\kern0pt}oclIsKindOf{\isacharparenleft}{\kern0pt}BrakeSystem{\isacharparenright}{\kern0pt}{\isacharparenright}{\kern0pt}{\isacharparenright}{\kern0pt}{\isachardoublequoteclose}\isadelimproof
\endisadelimproof
\isanewline}%
\SNIP{lemma:BrakeSystem-allInstances-at-pre-oclIsKindOfBrakeSystem-3}{%
\isadelimproof
\ \ \endisadelimproof
\isatagproof
\isakeywordONE{unfolding}\isamarkupfalse%
\ OclAllInstances{\isacharunderscore}{\kern0pt}at{\isacharunderscore}{\kern0pt}pre{\isacharunderscore}{\kern0pt}def%
\endisatagproof
\isanewline}%
\SNIP{lemma:BrakeSystem-allInstances-at-pre-oclIsKindOfBrakeSystem-4}{%
\isatagproof
\ \ \isakeywordONE{by}\isamarkupfalse%
{\isacharparenleft}{\kern0pt}rule\ BrakeSystem{\isacharunderscore}{\kern0pt}allInstances{\isacharunderscore}{\kern0pt}generic{\isacharunderscore}{\kern0pt}oclIsKindOf\isactrlsub B\isactrlsub r\isactrlsub a\isactrlsub k\isactrlsub e\isactrlsub S\isactrlsub y\isactrlsub s\isactrlsub t\isactrlsub e\isactrlsub m{\isacharparenright}{\kern0pt}\endisatagproof
\isadelimproof
\endisadelimproof
}%
\SNIP{lemma:BrakeComponent-allInstances-at-pre-oclIsKindOfBrakeComponent-0}{%
\setisabellecontext{Brake{\isacharunderscore}{\kern0pt}System}%
\isakeywordONE{lemma}\isamarkupfalse%
\ BrakeComponent{\isacharunderscore}{\kern0pt}allInstances{\isacharunderscore}{\kern0pt}at{\isacharunderscore}{\kern0pt}pre{\isacharunderscore}{\kern0pt}oclIsKindOf\isactrlsub B\isactrlsub r\isactrlsub a\isactrlsub k\isactrlsub e\isactrlsub C\isactrlsub o\isactrlsub m\isactrlsub p\isactrlsub o\isactrlsub n\isactrlsub e\isactrlsub n\isactrlsub t{\isacharcolon}{\kern0pt}\isanewline}%
\SNIP{lemma:BrakeComponent-allInstances-at-pre-oclIsKindOfBrakeComponent-1}{%
\ \ \isakeywordTWO{fixes}\ {\isasymtau}\ {\isacharcolon}{\kern0pt}{\isacharcolon}{\kern0pt}\ {\isachardoublequoteopen}{\isasymAA}\ st{\isachardoublequoteclose}\isanewline}%
\SNIP{lemma:BrakeComponent-allInstances-at-pre-oclIsKindOfBrakeComponent-2}{%
\ \ \isakeywordTWO{shows}\ {\isachardoublequoteopen}{\isasymtau}\ {\isasymTurnstile}\ {\isacharparenleft}{\kern0pt}BrakeComponent\ {\isachardot}{\kern0pt}allInstances{\isacharat}{\kern0pt}pre{\isacharparenleft}{\kern0pt}{\isacharparenright}{\kern0pt}{\isacharminus}{\kern0pt}{\isachargreater}{\kern0pt}forAll\isactrlsub S\isactrlsub e\isactrlsub t{\isacharparenleft}{\kern0pt}X\ {\isacharbar}{\kern0pt}\ X\ {\isachardot}{\kern0pt}oclIsKindOf{\isacharparenleft}{\kern0pt}BrakeComponent{\isacharparenright}{\kern0pt}{\isacharparenright}{\kern0pt}{\isacharparenright}{\kern0pt}{\isachardoublequoteclose}\isadelimproof
\endisadelimproof
\isanewline}%
\SNIP{lemma:BrakeComponent-allInstances-at-pre-oclIsKindOfBrakeComponent-3}{%
\isadelimproof
\ \ \endisadelimproof
\isatagproof
\isakeywordONE{unfolding}\isamarkupfalse%
\ OclAllInstances{\isacharunderscore}{\kern0pt}at{\isacharunderscore}{\kern0pt}pre{\isacharunderscore}{\kern0pt}def%
\endisatagproof
\isanewline}%
\SNIP{lemma:BrakeComponent-allInstances-at-pre-oclIsKindOfBrakeComponent-4}{%
\isatagproof
\ \ \isakeywordONE{by}\isamarkupfalse%
{\isacharparenleft}{\kern0pt}rule\ BrakeComponent{\isacharunderscore}{\kern0pt}allInstances{\isacharunderscore}{\kern0pt}generic{\isacharunderscore}{\kern0pt}oclIsKindOf\isactrlsub B\isactrlsub r\isactrlsub a\isactrlsub k\isactrlsub e\isactrlsub C\isactrlsub o\isactrlsub m\isactrlsub p\isactrlsub o\isactrlsub n\isactrlsub e\isactrlsub n\isactrlsub t{\isacharparenright}{\kern0pt}\endisatagproof
\isadelimproof
\endisadelimproof
}%
\SNIP{lemma:ABSSensor-allInstances-at-pre-oclIsKindOfABSSensor-0}{%
\setisabellecontext{Brake{\isacharunderscore}{\kern0pt}System}%
\isakeywordONE{lemma}\isamarkupfalse%
\ ABSSensor{\isacharunderscore}{\kern0pt}allInstances{\isacharunderscore}{\kern0pt}at{\isacharunderscore}{\kern0pt}pre{\isacharunderscore}{\kern0pt}oclIsKindOf\isactrlsub A\isactrlsub B\isactrlsub S\isactrlsub S\isactrlsub e\isactrlsub n\isactrlsub s\isactrlsub o\isactrlsub r{\isacharcolon}{\kern0pt}\isanewline}%
\SNIP{lemma:ABSSensor-allInstances-at-pre-oclIsKindOfABSSensor-1}{%
\ \ \isakeywordTWO{fixes}\ {\isasymtau}\ {\isacharcolon}{\kern0pt}{\isacharcolon}{\kern0pt}\ {\isachardoublequoteopen}{\isasymAA}\ st{\isachardoublequoteclose}\isanewline}%
\SNIP{lemma:ABSSensor-allInstances-at-pre-oclIsKindOfABSSensor-2}{%
\ \ \isakeywordTWO{shows}\ {\isachardoublequoteopen}{\isasymtau}\ {\isasymTurnstile}\ {\isacharparenleft}{\kern0pt}ABSSensor\ {\isachardot}{\kern0pt}allInstances{\isacharat}{\kern0pt}pre{\isacharparenleft}{\kern0pt}{\isacharparenright}{\kern0pt}{\isacharminus}{\kern0pt}{\isachargreater}{\kern0pt}forAll\isactrlsub S\isactrlsub e\isactrlsub t{\isacharparenleft}{\kern0pt}X\ {\isacharbar}{\kern0pt}\ X\ {\isachardot}{\kern0pt}oclIsKindOf{\isacharparenleft}{\kern0pt}ABSSensor{\isacharparenright}{\kern0pt}{\isacharparenright}{\kern0pt}{\isacharparenright}{\kern0pt}{\isachardoublequoteclose}\isadelimproof
\endisadelimproof
\isanewline}%
\SNIP{lemma:ABSSensor-allInstances-at-pre-oclIsKindOfABSSensor-3}{%
\isadelimproof
\ \ \endisadelimproof
\isatagproof
\isakeywordONE{unfolding}\isamarkupfalse%
\ OclAllInstances{\isacharunderscore}{\kern0pt}at{\isacharunderscore}{\kern0pt}pre{\isacharunderscore}{\kern0pt}def%
\endisatagproof
\isanewline}%
\SNIP{lemma:ABSSensor-allInstances-at-pre-oclIsKindOfABSSensor-4}{%
\isatagproof
\ \ \isakeywordONE{by}\isamarkupfalse%
{\isacharparenleft}{\kern0pt}rule\ ABSSensor{\isacharunderscore}{\kern0pt}allInstances{\isacharunderscore}{\kern0pt}generic{\isacharunderscore}{\kern0pt}oclIsKindOf\isactrlsub A\isactrlsub B\isactrlsub S\isactrlsub S\isactrlsub e\isactrlsub n\isactrlsub s\isactrlsub o\isactrlsub r{\isacharparenright}{\kern0pt}\endisatagproof
\isadelimproof
\endisadelimproof
}%
\SNIP{lemma:BrakeCaliper-allInstances-at-pre-oclIsKindOfBrakeCaliper-0}{%
\setisabellecontext{Brake{\isacharunderscore}{\kern0pt}System}%
\isakeywordONE{lemma}\isamarkupfalse%
\ BrakeCaliper{\isacharunderscore}{\kern0pt}allInstances{\isacharunderscore}{\kern0pt}at{\isacharunderscore}{\kern0pt}pre{\isacharunderscore}{\kern0pt}oclIsKindOf\isactrlsub B\isactrlsub r\isactrlsub a\isactrlsub k\isactrlsub e\isactrlsub C\isactrlsub a\isactrlsub l\isactrlsub i\isactrlsub p\isactrlsub e\isactrlsub r{\isacharcolon}{\kern0pt}\isanewline}%
\SNIP{lemma:BrakeCaliper-allInstances-at-pre-oclIsKindOfBrakeCaliper-1}{%
\ \ \isakeywordTWO{fixes}\ {\isasymtau}\ {\isacharcolon}{\kern0pt}{\isacharcolon}{\kern0pt}\ {\isachardoublequoteopen}{\isasymAA}\ st{\isachardoublequoteclose}\isanewline}%
\SNIP{lemma:BrakeCaliper-allInstances-at-pre-oclIsKindOfBrakeCaliper-2}{%
\ \ \isakeywordTWO{shows}\ {\isachardoublequoteopen}{\isasymtau}\ {\isasymTurnstile}\ {\isacharparenleft}{\kern0pt}BrakeCaliper\ {\isachardot}{\kern0pt}allInstances{\isacharat}{\kern0pt}pre{\isacharparenleft}{\kern0pt}{\isacharparenright}{\kern0pt}{\isacharminus}{\kern0pt}{\isachargreater}{\kern0pt}forAll\isactrlsub S\isactrlsub e\isactrlsub t{\isacharparenleft}{\kern0pt}X\ {\isacharbar}{\kern0pt}\ X\ {\isachardot}{\kern0pt}oclIsKindOf{\isacharparenleft}{\kern0pt}BrakeCaliper{\isacharparenright}{\kern0pt}{\isacharparenright}{\kern0pt}{\isacharparenright}{\kern0pt}{\isachardoublequoteclose}\isadelimproof
\endisadelimproof
\isanewline}%
\SNIP{lemma:BrakeCaliper-allInstances-at-pre-oclIsKindOfBrakeCaliper-3}{%
\isadelimproof
\ \ \endisadelimproof
\isatagproof
\isakeywordONE{unfolding}\isamarkupfalse%
\ OclAllInstances{\isacharunderscore}{\kern0pt}at{\isacharunderscore}{\kern0pt}pre{\isacharunderscore}{\kern0pt}def%
\endisatagproof
\isanewline}%
\SNIP{lemma:BrakeCaliper-allInstances-at-pre-oclIsKindOfBrakeCaliper-4}{%
\isatagproof
\ \ \isakeywordONE{by}\isamarkupfalse%
{\isacharparenleft}{\kern0pt}rule\ BrakeCaliper{\isacharunderscore}{\kern0pt}allInstances{\isacharunderscore}{\kern0pt}generic{\isacharunderscore}{\kern0pt}oclIsKindOf\isactrlsub B\isactrlsub r\isactrlsub a\isactrlsub k\isactrlsub e\isactrlsub C\isactrlsub a\isactrlsub l\isactrlsub i\isactrlsub p\isactrlsub e\isactrlsub r{\isacharparenright}{\kern0pt}\endisatagproof
\isadelimproof
\endisadelimproof
}%
\SNIP{lemma:BrakeHose-allInstances-at-pre-oclIsKindOfBrakeHose-0}{%
\setisabellecontext{Brake{\isacharunderscore}{\kern0pt}System}%
\isakeywordONE{lemma}\isamarkupfalse%
\ BrakeHose{\isacharunderscore}{\kern0pt}allInstances{\isacharunderscore}{\kern0pt}at{\isacharunderscore}{\kern0pt}pre{\isacharunderscore}{\kern0pt}oclIsKindOf\isactrlsub B\isactrlsub r\isactrlsub a\isactrlsub k\isactrlsub e\isactrlsub H\isactrlsub o\isactrlsub s\isactrlsub e{\isacharcolon}{\kern0pt}\isanewline}%
\SNIP{lemma:BrakeHose-allInstances-at-pre-oclIsKindOfBrakeHose-1}{%
\ \ \isakeywordTWO{fixes}\ {\isasymtau}\ {\isacharcolon}{\kern0pt}{\isacharcolon}{\kern0pt}\ {\isachardoublequoteopen}{\isasymAA}\ st{\isachardoublequoteclose}\isanewline}%
\SNIP{lemma:BrakeHose-allInstances-at-pre-oclIsKindOfBrakeHose-2}{%
\ \ \isakeywordTWO{shows}\ {\isachardoublequoteopen}{\isasymtau}\ {\isasymTurnstile}\ {\isacharparenleft}{\kern0pt}BrakeHose\ {\isachardot}{\kern0pt}allInstances{\isacharat}{\kern0pt}pre{\isacharparenleft}{\kern0pt}{\isacharparenright}{\kern0pt}{\isacharminus}{\kern0pt}{\isachargreater}{\kern0pt}forAll\isactrlsub S\isactrlsub e\isactrlsub t{\isacharparenleft}{\kern0pt}X\ {\isacharbar}{\kern0pt}\ X\ {\isachardot}{\kern0pt}oclIsKindOf{\isacharparenleft}{\kern0pt}BrakeHose{\isacharparenright}{\kern0pt}{\isacharparenright}{\kern0pt}{\isacharparenright}{\kern0pt}{\isachardoublequoteclose}\isadelimproof
\endisadelimproof
\isanewline}%
\SNIP{lemma:BrakeHose-allInstances-at-pre-oclIsKindOfBrakeHose-3}{%
\isadelimproof
\ \ \endisadelimproof
\isatagproof
\isakeywordONE{unfolding}\isamarkupfalse%
\ OclAllInstances{\isacharunderscore}{\kern0pt}at{\isacharunderscore}{\kern0pt}pre{\isacharunderscore}{\kern0pt}def%
\endisatagproof
\isanewline}%
\SNIP{lemma:BrakeHose-allInstances-at-pre-oclIsKindOfBrakeHose-4}{%
\isatagproof
\ \ \isakeywordONE{by}\isamarkupfalse%
{\isacharparenleft}{\kern0pt}rule\ BrakeHose{\isacharunderscore}{\kern0pt}allInstances{\isacharunderscore}{\kern0pt}generic{\isacharunderscore}{\kern0pt}oclIsKindOf\isactrlsub B\isactrlsub r\isactrlsub a\isactrlsub k\isactrlsub e\isactrlsub H\isactrlsub o\isactrlsub s\isactrlsub e{\isacharparenright}{\kern0pt}\endisatagproof
\isadelimproof
\endisadelimproof
}%
\SNIP{lemma:BrakeDisk-allInstances-at-pre-oclIsKindOfBrakeDisk-0}{%
\setisabellecontext{Brake{\isacharunderscore}{\kern0pt}System}%
\isakeywordONE{lemma}\isamarkupfalse%
\ BrakeDisk{\isacharunderscore}{\kern0pt}allInstances{\isacharunderscore}{\kern0pt}at{\isacharunderscore}{\kern0pt}pre{\isacharunderscore}{\kern0pt}oclIsKindOf\isactrlsub B\isactrlsub r\isactrlsub a\isactrlsub k\isactrlsub e\isactrlsub D\isactrlsub i\isactrlsub s\isactrlsub k{\isacharcolon}{\kern0pt}\isanewline}%
\SNIP{lemma:BrakeDisk-allInstances-at-pre-oclIsKindOfBrakeDisk-1}{%
\ \ \isakeywordTWO{fixes}\ {\isasymtau}\ {\isacharcolon}{\kern0pt}{\isacharcolon}{\kern0pt}\ {\isachardoublequoteopen}{\isasymAA}\ st{\isachardoublequoteclose}\isanewline}%
\SNIP{lemma:BrakeDisk-allInstances-at-pre-oclIsKindOfBrakeDisk-2}{%
\ \ \isakeywordTWO{shows}\ {\isachardoublequoteopen}{\isasymtau}\ {\isasymTurnstile}\ {\isacharparenleft}{\kern0pt}BrakeDisk\ {\isachardot}{\kern0pt}allInstances{\isacharat}{\kern0pt}pre{\isacharparenleft}{\kern0pt}{\isacharparenright}{\kern0pt}{\isacharminus}{\kern0pt}{\isachargreater}{\kern0pt}forAll\isactrlsub S\isactrlsub e\isactrlsub t{\isacharparenleft}{\kern0pt}X\ {\isacharbar}{\kern0pt}\ X\ {\isachardot}{\kern0pt}oclIsKindOf{\isacharparenleft}{\kern0pt}BrakeDisk{\isacharparenright}{\kern0pt}{\isacharparenright}{\kern0pt}{\isacharparenright}{\kern0pt}{\isachardoublequoteclose}\isadelimproof
\endisadelimproof
\isanewline}%
\SNIP{lemma:BrakeDisk-allInstances-at-pre-oclIsKindOfBrakeDisk-3}{%
\isadelimproof
\ \ \endisadelimproof
\isatagproof
\isakeywordONE{unfolding}\isamarkupfalse%
\ OclAllInstances{\isacharunderscore}{\kern0pt}at{\isacharunderscore}{\kern0pt}pre{\isacharunderscore}{\kern0pt}def%
\endisatagproof
\isanewline}%
\SNIP{lemma:BrakeDisk-allInstances-at-pre-oclIsKindOfBrakeDisk-4}{%
\isatagproof
\ \ \isakeywordONE{by}\isamarkupfalse%
{\isacharparenleft}{\kern0pt}rule\ BrakeDisk{\isacharunderscore}{\kern0pt}allInstances{\isacharunderscore}{\kern0pt}generic{\isacharunderscore}{\kern0pt}oclIsKindOf\isactrlsub B\isactrlsub r\isactrlsub a\isactrlsub k\isactrlsub e\isactrlsub D\isactrlsub i\isactrlsub s\isactrlsub k{\isacharparenright}{\kern0pt}\endisatagproof
\isadelimproof
\endisadelimproof
}%
\SNIP{lemma:BrakePad-allInstances-at-pre-oclIsKindOfBrakePad-0}{%
\setisabellecontext{Brake{\isacharunderscore}{\kern0pt}System}%
\isakeywordONE{lemma}\isamarkupfalse%
\ BrakePad{\isacharunderscore}{\kern0pt}allInstances{\isacharunderscore}{\kern0pt}at{\isacharunderscore}{\kern0pt}pre{\isacharunderscore}{\kern0pt}oclIsKindOf\isactrlsub B\isactrlsub r\isactrlsub a\isactrlsub k\isactrlsub e\isactrlsub P\isactrlsub a\isactrlsub d{\isacharcolon}{\kern0pt}\isanewline}%
\SNIP{lemma:BrakePad-allInstances-at-pre-oclIsKindOfBrakePad-1}{%
\ \ \isakeywordTWO{fixes}\ {\isasymtau}\ {\isacharcolon}{\kern0pt}{\isacharcolon}{\kern0pt}\ {\isachardoublequoteopen}{\isasymAA}\ st{\isachardoublequoteclose}\isanewline}%
\SNIP{lemma:BrakePad-allInstances-at-pre-oclIsKindOfBrakePad-2}{%
\ \ \isakeywordTWO{shows}\ {\isachardoublequoteopen}{\isasymtau}\ {\isasymTurnstile}\ {\isacharparenleft}{\kern0pt}BrakePad\ {\isachardot}{\kern0pt}allInstances{\isacharat}{\kern0pt}pre{\isacharparenleft}{\kern0pt}{\isacharparenright}{\kern0pt}{\isacharminus}{\kern0pt}{\isachargreater}{\kern0pt}forAll\isactrlsub S\isactrlsub e\isactrlsub t{\isacharparenleft}{\kern0pt}X\ {\isacharbar}{\kern0pt}\ X\ {\isachardot}{\kern0pt}oclIsKindOf{\isacharparenleft}{\kern0pt}BrakePad{\isacharparenright}{\kern0pt}{\isacharparenright}{\kern0pt}{\isacharparenright}{\kern0pt}{\isachardoublequoteclose}\isadelimproof
\endisadelimproof
\isanewline}%
\SNIP{lemma:BrakePad-allInstances-at-pre-oclIsKindOfBrakePad-3}{%
\isadelimproof
\ \ \endisadelimproof
\isatagproof
\isakeywordONE{unfolding}\isamarkupfalse%
\ OclAllInstances{\isacharunderscore}{\kern0pt}at{\isacharunderscore}{\kern0pt}pre{\isacharunderscore}{\kern0pt}def%
\endisatagproof
\isanewline}%
\SNIP{lemma:BrakePad-allInstances-at-pre-oclIsKindOfBrakePad-4}{%
\isatagproof
\ \ \isakeywordONE{by}\isamarkupfalse%
{\isacharparenleft}{\kern0pt}rule\ BrakePad{\isacharunderscore}{\kern0pt}allInstances{\isacharunderscore}{\kern0pt}generic{\isacharunderscore}{\kern0pt}oclIsKindOf\isactrlsub B\isactrlsub r\isactrlsub a\isactrlsub k\isactrlsub e\isactrlsub P\isactrlsub a\isactrlsub d{\isacharparenright}{\kern0pt}\endisatagproof
\isadelimproof
\endisadelimproof
}%
\SNIP{lemma:CAD-Model-allInstances-at-pre-oclIsKindOfCAD-Model-0}{%
\setisabellecontext{Brake{\isacharunderscore}{\kern0pt}System}%
\isakeywordONE{lemma}\isamarkupfalse%
\ CAD{\isacharunderscore}{\kern0pt}Model{\isacharunderscore}{\kern0pt}allInstances{\isacharunderscore}{\kern0pt}at{\isacharunderscore}{\kern0pt}pre{\isacharunderscore}{\kern0pt}oclIsKindOf\isactrlsub C\isactrlsub A\isactrlsub D\isactrlsub {\isacharunderscore}{\kern0pt}\isactrlsub M\isactrlsub o\isactrlsub d\isactrlsub e\isactrlsub l{\isacharcolon}{\kern0pt}\isanewline}%
\SNIP{lemma:CAD-Model-allInstances-at-pre-oclIsKindOfCAD-Model-1}{%
\ \ \isakeywordTWO{fixes}\ {\isasymtau}\ {\isacharcolon}{\kern0pt}{\isacharcolon}{\kern0pt}\ {\isachardoublequoteopen}{\isasymAA}\ st{\isachardoublequoteclose}\isanewline}%
\SNIP{lemma:CAD-Model-allInstances-at-pre-oclIsKindOfCAD-Model-2}{%
\ \ \isakeywordTWO{shows}\ {\isachardoublequoteopen}{\isasymtau}\ {\isasymTurnstile}\ {\isacharparenleft}{\kern0pt}CAD{\isacharunderscore}{\kern0pt}Model\ {\isachardot}{\kern0pt}allInstances{\isacharat}{\kern0pt}pre{\isacharparenleft}{\kern0pt}{\isacharparenright}{\kern0pt}{\isacharminus}{\kern0pt}{\isachargreater}{\kern0pt}forAll\isactrlsub S\isactrlsub e\isactrlsub t{\isacharparenleft}{\kern0pt}X\ {\isacharbar}{\kern0pt}\ X\ {\isachardot}{\kern0pt}oclIsKindOf{\isacharparenleft}{\kern0pt}CAD{\isacharunderscore}{\kern0pt}Model{\isacharparenright}{\kern0pt}{\isacharparenright}{\kern0pt}{\isacharparenright}{\kern0pt}{\isachardoublequoteclose}\isadelimproof
\endisadelimproof
\isanewline}%
\SNIP{lemma:CAD-Model-allInstances-at-pre-oclIsKindOfCAD-Model-3}{%
\isadelimproof
\ \ \endisadelimproof
\isatagproof
\isakeywordONE{unfolding}\isamarkupfalse%
\ OclAllInstances{\isacharunderscore}{\kern0pt}at{\isacharunderscore}{\kern0pt}pre{\isacharunderscore}{\kern0pt}def%
\endisatagproof
\isanewline}%
\SNIP{lemma:CAD-Model-allInstances-at-pre-oclIsKindOfCAD-Model-4}{%
\isatagproof
\ \ \isakeywordONE{by}\isamarkupfalse%
{\isacharparenleft}{\kern0pt}rule\ CAD{\isacharunderscore}{\kern0pt}Model{\isacharunderscore}{\kern0pt}allInstances{\isacharunderscore}{\kern0pt}generic{\isacharunderscore}{\kern0pt}oclIsKindOf\isactrlsub C\isactrlsub A\isactrlsub D\isactrlsub {\isacharunderscore}{\kern0pt}\isactrlsub M\isactrlsub o\isactrlsub d\isactrlsub e\isactrlsub l{\isacharparenright}{\kern0pt}\endisatagproof
\isadelimproof
\endisadelimproof
}%
\SNIP{lemma:Namespace-allInstances-at-pre-oclIsKindOfNamespace-0}{%
\setisabellecontext{Brake{\isacharunderscore}{\kern0pt}System}%
\isakeywordONE{lemma}\isamarkupfalse%
\ Namespace{\isacharunderscore}{\kern0pt}allInstances{\isacharunderscore}{\kern0pt}at{\isacharunderscore}{\kern0pt}pre{\isacharunderscore}{\kern0pt}oclIsKindOf\isactrlsub N\isactrlsub a\isactrlsub m\isactrlsub e\isactrlsub s\isactrlsub p\isactrlsub a\isactrlsub c\isactrlsub e{\isacharcolon}{\kern0pt}\isanewline}%
\SNIP{lemma:Namespace-allInstances-at-pre-oclIsKindOfNamespace-1}{%
\ \ \isakeywordTWO{fixes}\ {\isasymtau}\ {\isacharcolon}{\kern0pt}{\isacharcolon}{\kern0pt}\ {\isachardoublequoteopen}{\isasymAA}\ st{\isachardoublequoteclose}\isanewline}%
\SNIP{lemma:Namespace-allInstances-at-pre-oclIsKindOfNamespace-2}{%
\ \ \isakeywordTWO{shows}\ {\isachardoublequoteopen}{\isasymtau}\ {\isasymTurnstile}\ {\isacharparenleft}{\kern0pt}Namespace\ {\isachardot}{\kern0pt}allInstances{\isacharat}{\kern0pt}pre{\isacharparenleft}{\kern0pt}{\isacharparenright}{\kern0pt}{\isacharminus}{\kern0pt}{\isachargreater}{\kern0pt}forAll\isactrlsub S\isactrlsub e\isactrlsub t{\isacharparenleft}{\kern0pt}X\ {\isacharbar}{\kern0pt}\ X\ {\isachardot}{\kern0pt}oclIsKindOf{\isacharparenleft}{\kern0pt}Namespace{\isacharparenright}{\kern0pt}{\isacharparenright}{\kern0pt}{\isacharparenright}{\kern0pt}{\isachardoublequoteclose}\isadelimproof
\endisadelimproof
\isanewline}%
\SNIP{lemma:Namespace-allInstances-at-pre-oclIsKindOfNamespace-3}{%
\isadelimproof
\ \ \endisadelimproof
\isatagproof
\isakeywordONE{unfolding}\isamarkupfalse%
\ OclAllInstances{\isacharunderscore}{\kern0pt}at{\isacharunderscore}{\kern0pt}pre{\isacharunderscore}{\kern0pt}def%
\endisatagproof
\isanewline}%
\SNIP{lemma:Namespace-allInstances-at-pre-oclIsKindOfNamespace-4}{%
\isatagproof
\ \ \isakeywordONE{by}\isamarkupfalse%
{\isacharparenleft}{\kern0pt}rule\ Namespace{\isacharunderscore}{\kern0pt}allInstances{\isacharunderscore}{\kern0pt}generic{\isacharunderscore}{\kern0pt}oclIsKindOf\isactrlsub N\isactrlsub a\isactrlsub m\isactrlsub e\isactrlsub s\isactrlsub p\isactrlsub a\isactrlsub c\isactrlsub e{\isacharparenright}{\kern0pt}\endisatagproof
\isadelimproof
\endisadelimproof
}%
\SNIP{lemma:Parameter-allInstances-at-pre-oclIsKindOfParameter-0}{%
\setisabellecontext{Brake{\isacharunderscore}{\kern0pt}System}%
\isakeywordONE{lemma}\isamarkupfalse%
\ Parameter{\isacharunderscore}{\kern0pt}allInstances{\isacharunderscore}{\kern0pt}at{\isacharunderscore}{\kern0pt}pre{\isacharunderscore}{\kern0pt}oclIsKindOf\isactrlsub P\isactrlsub a\isactrlsub r\isactrlsub a\isactrlsub m\isactrlsub e\isactrlsub t\isactrlsub e\isactrlsub r{\isacharcolon}{\kern0pt}\isanewline}%
\SNIP{lemma:Parameter-allInstances-at-pre-oclIsKindOfParameter-1}{%
\ \ \isakeywordTWO{fixes}\ {\isasymtau}\ {\isacharcolon}{\kern0pt}{\isacharcolon}{\kern0pt}\ {\isachardoublequoteopen}{\isasymAA}\ st{\isachardoublequoteclose}\isanewline}%
\SNIP{lemma:Parameter-allInstances-at-pre-oclIsKindOfParameter-2}{%
\ \ \isakeywordTWO{shows}\ {\isachardoublequoteopen}{\isasymtau}\ {\isasymTurnstile}\ {\isacharparenleft}{\kern0pt}Parameter\ {\isachardot}{\kern0pt}allInstances{\isacharat}{\kern0pt}pre{\isacharparenleft}{\kern0pt}{\isacharparenright}{\kern0pt}{\isacharminus}{\kern0pt}{\isachargreater}{\kern0pt}forAll\isactrlsub S\isactrlsub e\isactrlsub t{\isacharparenleft}{\kern0pt}X\ {\isacharbar}{\kern0pt}\ X\ {\isachardot}{\kern0pt}oclIsKindOf{\isacharparenleft}{\kern0pt}Parameter{\isacharparenright}{\kern0pt}{\isacharparenright}{\kern0pt}{\isacharparenright}{\kern0pt}{\isachardoublequoteclose}\isadelimproof
\endisadelimproof
\isanewline}%
\SNIP{lemma:Parameter-allInstances-at-pre-oclIsKindOfParameter-3}{%
\isadelimproof
\ \ \endisadelimproof
\isatagproof
\isakeywordONE{unfolding}\isamarkupfalse%
\ OclAllInstances{\isacharunderscore}{\kern0pt}at{\isacharunderscore}{\kern0pt}pre{\isacharunderscore}{\kern0pt}def%
\endisatagproof
\isanewline}%
\SNIP{lemma:Parameter-allInstances-at-pre-oclIsKindOfParameter-4}{%
\isatagproof
\ \ \isakeywordONE{by}\isamarkupfalse%
{\isacharparenleft}{\kern0pt}rule\ Parameter{\isacharunderscore}{\kern0pt}allInstances{\isacharunderscore}{\kern0pt}generic{\isacharunderscore}{\kern0pt}oclIsKindOf\isactrlsub P\isactrlsub a\isactrlsub r\isactrlsub a\isactrlsub m\isactrlsub e\isactrlsub t\isactrlsub e\isactrlsub r{\isacharparenright}{\kern0pt}\endisatagproof
\isadelimproof
\endisadelimproof
}%
\SNIP{lemma:NumericParameter-allInstances-at-pre-oclIsKindOfNumericParameter-0}{%
\setisabellecontext{Brake{\isacharunderscore}{\kern0pt}System}%
\isakeywordONE{lemma}\isamarkupfalse%
\ NumericParameter{\isacharunderscore}{\kern0pt}allInstances{\isacharunderscore}{\kern0pt}at{\isacharunderscore}{\kern0pt}pre{\isacharunderscore}{\kern0pt}oclIsKindOf\isactrlsub N\isactrlsub u\isactrlsub m\isactrlsub e\isactrlsub r\isactrlsub i\isactrlsub c\isactrlsub P\isactrlsub a\isactrlsub r\isactrlsub a\isactrlsub m\isactrlsub e\isactrlsub t\isactrlsub e\isactrlsub r{\isacharcolon}{\kern0pt}\isanewline}%
\SNIP{lemma:NumericParameter-allInstances-at-pre-oclIsKindOfNumericParameter-1}{%
\ \ \isakeywordTWO{fixes}\ {\isasymtau}\ {\isacharcolon}{\kern0pt}{\isacharcolon}{\kern0pt}\ {\isachardoublequoteopen}{\isasymAA}\ st{\isachardoublequoteclose}\isanewline}%
\SNIP{lemma:NumericParameter-allInstances-at-pre-oclIsKindOfNumericParameter-2}{%
\ \ \isakeywordTWO{shows}\ {\isachardoublequoteopen}{\isasymtau}\ {\isasymTurnstile}\isanewline}%
\SNIP{lemma:NumericParameter-allInstances-at-pre-oclIsKindOfNumericParameter-3}{%
\ \ \ \ {\isacharparenleft}{\kern0pt}NumericParameter\ {\isachardot}{\kern0pt}allInstances{\isacharat}{\kern0pt}pre{\isacharparenleft}{\kern0pt}{\isacharparenright}{\kern0pt}{\isacharminus}{\kern0pt}{\isachargreater}{\kern0pt}forAll\isactrlsub S\isactrlsub e\isactrlsub t{\isacharparenleft}{\kern0pt}X\ {\isacharbar}{\kern0pt}\ X\ {\isachardot}{\kern0pt}oclIsKindOf{\isacharparenleft}{\kern0pt}NumericParameter{\isacharparenright}{\kern0pt}{\isacharparenright}{\kern0pt}{\isacharparenright}{\kern0pt}{\isachardoublequoteclose}\isadelimproof
\endisadelimproof
\isanewline}%
\SNIP{lemma:NumericParameter-allInstances-at-pre-oclIsKindOfNumericParameter-4}{%
\isadelimproof
\ \ \endisadelimproof
\isatagproof
\isakeywordONE{unfolding}\isamarkupfalse%
\ OclAllInstances{\isacharunderscore}{\kern0pt}at{\isacharunderscore}{\kern0pt}pre{\isacharunderscore}{\kern0pt}def%
\endisatagproof
\isanewline}%
\SNIP{lemma:NumericParameter-allInstances-at-pre-oclIsKindOfNumericParameter-5}{%
\isatagproof
\ \ \isakeywordONE{by}\isamarkupfalse%
{\isacharparenleft}{\kern0pt}rule\ NumericParameter{\isacharunderscore}{\kern0pt}allInstances{\isacharunderscore}{\kern0pt}generic{\isacharunderscore}{\kern0pt}oclIsKindOf\isactrlsub N\isactrlsub u\isactrlsub m\isactrlsub e\isactrlsub r\isactrlsub i\isactrlsub c\isactrlsub P\isactrlsub a\isactrlsub r\isactrlsub a\isactrlsub m\isactrlsub e\isactrlsub t\isactrlsub e\isactrlsub r{\isacharparenright}{\kern0pt}\endisatagproof
\isadelimproof
\endisadelimproof
}%
\SNIP{lemma:StringParameter-allInstances-at-pre-oclIsKindOfStringParameter-0}{%
\setisabellecontext{Brake{\isacharunderscore}{\kern0pt}System}%
\isakeywordONE{lemma}\isamarkupfalse%
\ StringParameter{\isacharunderscore}{\kern0pt}allInstances{\isacharunderscore}{\kern0pt}at{\isacharunderscore}{\kern0pt}pre{\isacharunderscore}{\kern0pt}oclIsKindOf\isactrlsub S\isactrlsub t\isactrlsub r\isactrlsub i\isactrlsub n\isactrlsub g\isactrlsub P\isactrlsub a\isactrlsub r\isactrlsub a\isactrlsub m\isactrlsub e\isactrlsub t\isactrlsub e\isactrlsub r{\isacharcolon}{\kern0pt}\isanewline}%
\SNIP{lemma:StringParameter-allInstances-at-pre-oclIsKindOfStringParameter-1}{%
\ \ \isakeywordTWO{fixes}\ {\isasymtau}\ {\isacharcolon}{\kern0pt}{\isacharcolon}{\kern0pt}\ {\isachardoublequoteopen}{\isasymAA}\ st{\isachardoublequoteclose}\isanewline}%
\SNIP{lemma:StringParameter-allInstances-at-pre-oclIsKindOfStringParameter-2}{%
\ \ \isakeywordTWO{shows}\ {\isachardoublequoteopen}{\isasymtau}\ {\isasymTurnstile}\isanewline}%
\SNIP{lemma:StringParameter-allInstances-at-pre-oclIsKindOfStringParameter-3}{%
\ \ \ \ {\isacharparenleft}{\kern0pt}StringParameter\ {\isachardot}{\kern0pt}allInstances{\isacharat}{\kern0pt}pre{\isacharparenleft}{\kern0pt}{\isacharparenright}{\kern0pt}{\isacharminus}{\kern0pt}{\isachargreater}{\kern0pt}forAll\isactrlsub S\isactrlsub e\isactrlsub t{\isacharparenleft}{\kern0pt}X\ {\isacharbar}{\kern0pt}\ X\ {\isachardot}{\kern0pt}oclIsKindOf{\isacharparenleft}{\kern0pt}StringParameter{\isacharparenright}{\kern0pt}{\isacharparenright}{\kern0pt}{\isacharparenright}{\kern0pt}{\isachardoublequoteclose}\isadelimproof
\endisadelimproof
\isanewline}%
\SNIP{lemma:StringParameter-allInstances-at-pre-oclIsKindOfStringParameter-4}{%
\isadelimproof
\ \ \endisadelimproof
\isatagproof
\isakeywordONE{unfolding}\isamarkupfalse%
\ OclAllInstances{\isacharunderscore}{\kern0pt}at{\isacharunderscore}{\kern0pt}pre{\isacharunderscore}{\kern0pt}def%
\endisatagproof
\isanewline}%
\SNIP{lemma:StringParameter-allInstances-at-pre-oclIsKindOfStringParameter-5}{%
\isatagproof
\ \ \isakeywordONE{by}\isamarkupfalse%
{\isacharparenleft}{\kern0pt}rule\ StringParameter{\isacharunderscore}{\kern0pt}allInstances{\isacharunderscore}{\kern0pt}generic{\isacharunderscore}{\kern0pt}oclIsKindOf\isactrlsub S\isactrlsub t\isactrlsub r\isactrlsub i\isactrlsub n\isactrlsub g\isactrlsub P\isactrlsub a\isactrlsub r\isactrlsub a\isactrlsub m\isactrlsub e\isactrlsub t\isactrlsub e\isactrlsub r{\isacharparenright}{\kern0pt}\endisatagproof
\isadelimproof
\endisadelimproof
}%
\SNIP{lemma:BooleanParameter-allInstances-at-pre-oclIsKindOfBooleanParameter-0}{%
\setisabellecontext{Brake{\isacharunderscore}{\kern0pt}System}%
\isakeywordONE{lemma}\isamarkupfalse%
\ BooleanParameter{\isacharunderscore}{\kern0pt}allInstances{\isacharunderscore}{\kern0pt}at{\isacharunderscore}{\kern0pt}pre{\isacharunderscore}{\kern0pt}oclIsKindOf\isactrlsub B\isactrlsub o\isactrlsub o\isactrlsub l\isactrlsub e\isactrlsub a\isactrlsub n\isactrlsub P\isactrlsub a\isactrlsub r\isactrlsub a\isactrlsub m\isactrlsub e\isactrlsub t\isactrlsub e\isactrlsub r{\isacharcolon}{\kern0pt}\isanewline}%
\SNIP{lemma:BooleanParameter-allInstances-at-pre-oclIsKindOfBooleanParameter-1}{%
\ \ \isakeywordTWO{fixes}\ {\isasymtau}\ {\isacharcolon}{\kern0pt}{\isacharcolon}{\kern0pt}\ {\isachardoublequoteopen}{\isasymAA}\ st{\isachardoublequoteclose}\isanewline}%
\SNIP{lemma:BooleanParameter-allInstances-at-pre-oclIsKindOfBooleanParameter-2}{%
\ \ \isakeywordTWO{shows}\ {\isachardoublequoteopen}{\isasymtau}\ {\isasymTurnstile}\isanewline}%
\SNIP{lemma:BooleanParameter-allInstances-at-pre-oclIsKindOfBooleanParameter-3}{%
\ \ \ \ {\isacharparenleft}{\kern0pt}BooleanParameter\ {\isachardot}{\kern0pt}allInstances{\isacharat}{\kern0pt}pre{\isacharparenleft}{\kern0pt}{\isacharparenright}{\kern0pt}{\isacharminus}{\kern0pt}{\isachargreater}{\kern0pt}forAll\isactrlsub S\isactrlsub e\isactrlsub t{\isacharparenleft}{\kern0pt}X\ {\isacharbar}{\kern0pt}\ X\ {\isachardot}{\kern0pt}oclIsKindOf{\isacharparenleft}{\kern0pt}BooleanParameter{\isacharparenright}{\kern0pt}{\isacharparenright}{\kern0pt}{\isacharparenright}{\kern0pt}{\isachardoublequoteclose}\isadelimproof
\endisadelimproof
\isanewline}%
\SNIP{lemma:BooleanParameter-allInstances-at-pre-oclIsKindOfBooleanParameter-4}{%
\isadelimproof
\ \ \endisadelimproof
\isatagproof
\isakeywordONE{unfolding}\isamarkupfalse%
\ OclAllInstances{\isacharunderscore}{\kern0pt}at{\isacharunderscore}{\kern0pt}pre{\isacharunderscore}{\kern0pt}def%
\endisatagproof
\isanewline}%
\SNIP{lemma:BooleanParameter-allInstances-at-pre-oclIsKindOfBooleanParameter-5}{%
\isatagproof
\ \ \isakeywordONE{by}\isamarkupfalse%
{\isacharparenleft}{\kern0pt}rule\ BooleanParameter{\isacharunderscore}{\kern0pt}allInstances{\isacharunderscore}{\kern0pt}generic{\isacharunderscore}{\kern0pt}oclIsKindOf\isactrlsub B\isactrlsub o\isactrlsub o\isactrlsub l\isactrlsub e\isactrlsub a\isactrlsub n\isactrlsub P\isactrlsub a\isactrlsub r\isactrlsub a\isactrlsub m\isactrlsub e\isactrlsub t\isactrlsub e\isactrlsub r{\isacharparenright}{\kern0pt}\endisatagproof
\isadelimproof
\endisadelimproof
}%
\SNIP{subsection:19b24a-0}{%
\setisabellecontext{Brake{\isacharunderscore}{\kern0pt}System}%
\isadelimdocument
\endisadelimdocument
\isatagdocument
OCL Usage of Accessors\isamarkuptrue%
\endisatagdocument
\isadelimdocument
\endisadelimdocument
}%
\SNIP{definition:oidBrakeCaliper----------0}{%
\setisabellecontext{Brake{\isacharunderscore}{\kern0pt}System}%
\isakeywordONE{definition}\isamarkupfalse%
\ oid\isactrlsub B\isactrlsub r\isactrlsub a\isactrlsub k\isactrlsub e\isactrlsub C\isactrlsub a\isactrlsub l\isactrlsub i\isactrlsub p\isactrlsub e\isactrlsub r{\isasymB}{\isasymR}{\isasymA}{\isasymK}{\isasymE}{\isasymP}{\isasymA}{\isasymD}{\isasymS}\ {\isacharcolon}{\kern0pt}{\isacharcolon}{\kern0pt}\ oid\ \isakeywordTWO{where}\isanewline}%
\SNIP{definition:oidBrakeCaliper----------1}{%
\ \ {\isachardoublequoteopen}oid\isactrlsub B\isactrlsub r\isactrlsub a\isactrlsub k\isactrlsub e\isactrlsub C\isactrlsub a\isactrlsub l\isactrlsub i\isactrlsub p\isactrlsub e\isactrlsub r{\isasymB}{\isasymR}{\isasymA}{\isasymK}{\isasymE}{\isasymP}{\isasymA}{\isasymD}{\isasymS}\ {\isasymequiv}\ {\isadigit{2}}{\isadigit{0}}{\isachardoublequoteclose}}%
\SNIP{definition:oidNamespace-----------0}{%
\setisabellecontext{Brake{\isacharunderscore}{\kern0pt}System}%
\isakeywordONE{definition}\isamarkupfalse%
\ oid\isactrlsub N\isactrlsub a\isactrlsub m\isactrlsub e\isactrlsub s\isactrlsub p\isactrlsub a\isactrlsub c\isactrlsub e{\isasymP}{\isasymA}{\isasymR}{\isasymA}{\isasymM}{\isasymE}{\isasymT}{\isasymE}{\isasymR}{\isasymS}\ {\isacharcolon}{\kern0pt}{\isacharcolon}{\kern0pt}\ oid\ \isakeywordTWO{where}\isanewline}%
\SNIP{definition:oidNamespace-----------1}{%
\ \ {\isachardoublequoteopen}oid\isactrlsub N\isactrlsub a\isactrlsub m\isactrlsub e\isactrlsub s\isactrlsub p\isactrlsub a\isactrlsub c\isactrlsub e{\isasymP}{\isasymA}{\isasymR}{\isasymA}{\isasymM}{\isasymE}{\isasymT}{\isasymE}{\isasymR}{\isasymS}\ {\isasymequiv}\ {\isadigit{3}}{\isadigit{0}}{\isachardoublequoteclose}}%
\SNIP{definition:oidCAD-Model-----------0}{%
\setisabellecontext{Brake{\isacharunderscore}{\kern0pt}System}%
\isakeywordONE{definition}\isamarkupfalse%
\ oid\isactrlsub C\isactrlsub A\isactrlsub D\isactrlsub {\isacharunderscore}{\kern0pt}\isactrlsub M\isactrlsub o\isactrlsub d\isactrlsub e\isactrlsub l{\isasymN}{\isasymA}{\isasymM}{\isasymE}{\isasymS}{\isasymP}{\isasymA}{\isasymC}{\isasymE}{\isasymS}\ {\isacharcolon}{\kern0pt}{\isacharcolon}{\kern0pt}\ oid\ \isakeywordTWO{where}\isanewline}%
\SNIP{definition:oidCAD-Model-----------1}{%
\ \ {\isachardoublequoteopen}oid\isactrlsub C\isactrlsub A\isactrlsub D\isactrlsub {\isacharunderscore}{\kern0pt}\isactrlsub M\isactrlsub o\isactrlsub d\isactrlsub e\isactrlsub l{\isasymN}{\isasymA}{\isasymM}{\isasymE}{\isasymS}{\isasymP}{\isasymA}{\isasymC}{\isasymE}{\isasymS}\ {\isasymequiv}\ {\isadigit{4}}{\isadigit{0}}{\isachardoublequoteclose}}%
\SNIP{definition:oidBrakeSystem----------------0}{%
\setisabellecontext{Brake{\isacharunderscore}{\kern0pt}System}%
\isakeywordONE{definition}\isamarkupfalse%
\ oid\isactrlsub B\isactrlsub r\isactrlsub a\isactrlsub k\isactrlsub e\isactrlsub S\isactrlsub y\isactrlsub s\isactrlsub t\isactrlsub e\isactrlsub m{\isasymB}{\isasymR}{\isasymA}{\isasymK}{\isasymE}{\isasymC}{\isasymO}{\isasymM}{\isasymP}{\isasymO}{\isasymN}{\isasymE}{\isasymN}{\isasymT}{\isasymS}\ {\isacharcolon}{\kern0pt}{\isacharcolon}{\kern0pt}\ oid\ \isakeywordTWO{where}\isanewline}%
\SNIP{definition:oidBrakeSystem----------------1}{%
\ \ {\isachardoublequoteopen}oid\isactrlsub B\isactrlsub r\isactrlsub a\isactrlsub k\isactrlsub e\isactrlsub S\isactrlsub y\isactrlsub s\isactrlsub t\isactrlsub e\isactrlsub m{\isasymB}{\isasymR}{\isasymA}{\isasymK}{\isasymE}{\isasymC}{\isasymO}{\isasymM}{\isasymP}{\isasymO}{\isasymN}{\isasymE}{\isasymN}{\isasymT}{\isasymS}\ {\isasymequiv}\ {\isadigit{5}}{\isadigit{0}}{\isachardoublequoteclose}}%
\SNIP{subsubsection:073666-0}{%
\setisabellecontext{Brake{\isacharunderscore}{\kern0pt}System}%
\isadelimdocument
\endisadelimdocument
\isatagdocument
Auxiliary Definitions\isamarkuptrue%
\endisatagdocument
\isadelimdocument
\endisadelimdocument
}%
\SNIP{definition:eval-extract-0}{%
\setisabellecontext{Brake{\isacharunderscore}{\kern0pt}System}%
\isakeywordONE{definition}\isamarkupfalse%
\ eval{\isacharunderscore}{\kern0pt}extract\ {\isacharcolon}{\kern0pt}{\isacharcolon}{\kern0pt}\ {\isachardoublequoteopen}{\isacharparenleft}{\kern0pt}{\isasymAA}{\isacharcomma}{\kern0pt}\ {\isacharparenleft}{\kern0pt}{\isacharprime}{\kern0pt}{\isasymalpha}{\isacharcolon}{\kern0pt}{\isacharcolon}{\kern0pt}object{\isacharparenright}{\kern0pt}\ option\ option{\isacharparenright}{\kern0pt}\ val\ {\isasymRightarrow}\isanewline}%
\SNIP{definition:eval-extract-1}{%
\ \ \ \ \ \ \ \ \ \ \ \ \ \ \ \ \ \ \ \ \ \ \ \ \ \ \ \ \ \ {\isacharparenleft}{\kern0pt}oid\ {\isasymRightarrow}\ {\isacharparenleft}{\kern0pt}{\isasymAA}{\isacharcomma}{\kern0pt}\ {\isacharprime}{\kern0pt}{\isasymbeta}{\isacharcolon}{\kern0pt}{\isacharcolon}{\kern0pt}null{\isacharparenright}{\kern0pt}\ val{\isacharparenright}{\kern0pt}\ {\isasymRightarrow}\isanewline}%
\SNIP{definition:eval-extract-2}{%
\ \ \ \ \ \ \ \ \ \ \ \ \ \ \ \ \ \ \ \ \ \ \ \ \ \ \ \ \ \ {\isacharparenleft}{\kern0pt}{\isasymAA}{\isacharcomma}{\kern0pt}\ {\isacharprime}{\kern0pt}{\isasymbeta}{\isacharparenright}{\kern0pt}\ val{\isachardoublequoteclose}\ \isakeywordTWO{where}\isanewline}%
\SNIP{definition:eval-extract-3}{%
\ \ {\isachardoublequoteopen}eval{\isacharunderscore}{\kern0pt}extract\ X\ f\ {\isasymequiv}\ {\isacharparenleft}{\kern0pt}{\isasymlambda}\ {\isasymtau}\ {\isacharcolon}{\kern0pt}{\isacharcolon}{\kern0pt}\ {\isasymAA}\ st{\isachardot}{\kern0pt}\isanewline}%
\SNIP{definition:eval-extract-4}{%
\ \ \ \ \ \ case\ {\isacharparenleft}{\kern0pt}X\ {\isacharcolon}{\kern0pt}{\isacharcolon}{\kern0pt}\ {\isacharparenleft}{\kern0pt}{\isasymAA}{\isacharcomma}{\kern0pt}\ {\isasymlangle}{\isasymlangle}{\isacharprime}{\kern0pt}{\isasymalpha}{\isasymrangle}\isactrlsub {\isasymbottom}{\isasymrangle}\isactrlsub {\isasymbottom}{\isacharparenright}{\kern0pt}\ val{\isacharparenright}{\kern0pt}\ {\isasymtau}\ of\isanewline}%
\SNIP{definition:eval-extract-5}{%
\ \ \ \ \ \ \ \ {\isasymbottom}\ \ \ \ \ \ {\isasymRightarrow}\ invalid\ {\isasymtau}\ {\isacharbar}{\kern0pt}\ \ %
\isamarkupcmt{exception propagation%
}\isanewline}%
\SNIP{definition:eval-extract-6}{%
\ \ \ \ \ \ \ \ {\isasymlfloor}{\isasymbottom}{\isasymrfloor}\ \ \ \ {\isasymRightarrow}\ invalid\ {\isasymtau}\ {\isacharbar}{\kern0pt}\ \ %
\isamarkupcmt{dereferencing null pointer%
}\isanewline}%
\SNIP{definition:eval-extract-7}{%
\ \ \ \ \ \ \ \ {\isasymlfloor}{\isasymlfloor}obj{\isasymrfloor}{\isasymrfloor}\ {\isasymRightarrow}\ f\ {\isacharparenleft}{\kern0pt}oid{\isacharunderscore}{\kern0pt}of\ obj{\isacharparenright}{\kern0pt}\ {\isasymtau}{\isacharparenright}{\kern0pt}{\isachardoublequoteclose}}%
\SNIP{definition:deref-assocs-0}{%
\setisabellecontext{Brake{\isacharunderscore}{\kern0pt}System}%
\isakeywordONE{definition}\isamarkupfalse%
\ deref{\isacharunderscore}{\kern0pt}assocs\ {\isacharcolon}{\kern0pt}{\isacharcolon}{\kern0pt}\ {\isachardoublequoteopen}{\isacharparenleft}{\kern0pt}{\isacharparenleft}{\kern0pt}{\isasymAA}{\isacharcomma}{\kern0pt}\ {\isasymAA}\ state{\isacharparenright}{\kern0pt}\ val{\isacharparenright}{\kern0pt}\ {\isasymRightarrow}\isanewline}%
\SNIP{definition:deref-assocs-1}{%
\ \ \ \ \ \ \ \ \ \ \ \ \ \ \ \ \ \ \ \ \ \ \ \ \ \ \ \ \ \ \ \ {\isacharparenleft}{\kern0pt}oid\ list\ list\ {\isasymRightarrow}\ oid\ list\ {\isasymtimes}\ oid\ list{\isacharparenright}{\kern0pt}\ {\isasymRightarrow}\isanewline}%
\SNIP{definition:deref-assocs-2}{%
\ \ \ \ \ \ \ \ \ \ \ \ \ \ \ \ \ \ \ \ \ \ \ \ \ \ \ \ \ \ \ \ oid\ {\isasymRightarrow}\ {\isacharparenleft}{\kern0pt}oid\ list\ {\isasymRightarrow}\ {\isacharparenleft}{\kern0pt}{\isasymAA}{\isacharcomma}{\kern0pt}\ {\isacharprime}{\kern0pt}{\isasymalpha}{\isacharcolon}{\kern0pt}{\isacharcolon}{\kern0pt}null{\isacharparenright}{\kern0pt}\ val{\isacharparenright}{\kern0pt}\ {\isasymRightarrow}\isanewline}%
\SNIP{definition:deref-assocs-3}{%
\ \ \ \ \ \ \ \ \ \ \ \ \ \ \ \ \ \ \ \ \ \ \ \ \ \ \ \ \ \ \ \ oid\ {\isasymRightarrow}\ {\isacharparenleft}{\kern0pt}{\isasymAA}{\isacharcomma}{\kern0pt}\ {\isacharprime}{\kern0pt}{\isasymalpha}{\isacharparenright}{\kern0pt}\ val{\isachardoublequoteclose}\ \isakeywordTWO{where}\isanewline}%
\SNIP{definition:deref-assocs-4}{%
\ \ {\isachardoublequoteopen}deref{\isacharunderscore}{\kern0pt}assocs\ pre\isactrlsub p\isactrlsub o\isactrlsub s\isactrlsub t\ to\isactrlsub f\isactrlsub r\isactrlsub o\isactrlsub m\ assoc\isactrlsub o\isactrlsub i\isactrlsub d\ f\ oid\ {\isasymequiv}\ {\isacharparenleft}{\kern0pt}{\isasymlambda}\ {\isasymtau}\ {\isacharcolon}{\kern0pt}{\isacharcolon}{\kern0pt}\ {\isasymAA}\ st{\isachardot}{\kern0pt}\isanewline}%
\SNIP{definition:deref-assocs-5}{%
\ \ \ \ \ \ case\ {\isacharparenleft}{\kern0pt}assocs\ {\isacharparenleft}{\kern0pt}pre\isactrlsub p\isactrlsub o\isactrlsub s\isactrlsub t\ {\isasymtau}{\isacharparenright}{\kern0pt}{\isacharparenright}{\kern0pt}\ assoc\isactrlsub o\isactrlsub i\isactrlsub d\ of\isanewline}%
\SNIP{definition:deref-assocs-6}{%
\ \ \ \ \ \ \ \ {\isasymlfloor}S{\isacharcolon}{\kern0pt}{\isacharcolon}{\kern0pt}oid\ list\ list\ list{\isasymrfloor}\ {\isasymRightarrow}\isanewline}%
\SNIP{definition:deref-assocs-7}{%
\ \ \ \ \ \ \ \ \ \ f\ {\isacharparenleft}{\kern0pt}list\isactrlsub f\isactrlsub l\isactrlsub a\isactrlsub t\isactrlsub t\isactrlsub e\isactrlsub n\ {\isacharparenleft}{\kern0pt}map\ {\isacharparenleft}{\kern0pt}post\isactrlsub s\isactrlsub t\isactrlsub a\isactrlsub t\isactrlsub e\ {\isasymcirc}\ to\isactrlsub f\isactrlsub r\isactrlsub o\isactrlsub m{\isacharparenright}{\kern0pt}\isanewline}%
\SNIP{definition:deref-assocs-8}{%
\ \ \ \ \ \ \ \ \ \ \ \ {\isacharparenleft}{\kern0pt}filter\ {\isacharparenleft}{\kern0pt}{\isasymlambda}\ p\ {\isacharcolon}{\kern0pt}{\isacharcolon}{\kern0pt}\ {\isacharparenleft}{\kern0pt}oid\ list\ list{\isacharparenright}{\kern0pt}{\isachardot}{\kern0pt}\isanewline}%
\SNIP{definition:deref-assocs-9}{%
\ \ \ \ \ \ \ \ \ \ \ \ \ \ \ \ \ \ \ \ \ \ List{\isachardot}{\kern0pt}member\ {\isacharparenleft}{\kern0pt}pre\isactrlsub s\isactrlsub t\isactrlsub a\isactrlsub t\isactrlsub e\ {\isacharparenleft}{\kern0pt}to\isactrlsub f\isactrlsub r\isactrlsub o\isactrlsub m\ p{\isacharparenright}{\kern0pt}{\isacharparenright}{\kern0pt}\ oid{\isacharparenright}{\kern0pt}\ S{\isacharparenright}{\kern0pt}{\isacharparenright}{\kern0pt}{\isacharparenright}{\kern0pt}\ {\isasymtau}\ {\isacharbar}{\kern0pt}\isanewline}%
\SNIP{definition:deref-assocs-10}{%
\ \ \ \ \ \ \ \ {\isacharunderscore}{\kern0pt}\ {\isasymRightarrow}\ invalid\ {\isasymtau}{\isacharparenright}{\kern0pt}{\isachardoublequoteclose}}%
\SNIP{definition:deref-oidBrakeSystem-0}{%
\setisabellecontext{Brake{\isacharunderscore}{\kern0pt}System}%
\isakeywordONE{definition}\isamarkupfalse%
\ deref{\isacharunderscore}{\kern0pt}oid\isactrlsub B\isactrlsub r\isactrlsub a\isactrlsub k\isactrlsub e\isactrlsub S\isactrlsub y\isactrlsub s\isactrlsub t\isactrlsub e\isactrlsub m\ {\isacharcolon}{\kern0pt}{\isacharcolon}{\kern0pt}\ {\isachardoublequoteopen}{\isacharparenleft}{\kern0pt}{\isacharparenleft}{\kern0pt}{\isasymAA}{\isacharcomma}{\kern0pt}\ {\isasymAA}\ state{\isacharparenright}{\kern0pt}\ val{\isacharparenright}{\kern0pt}\ {\isasymRightarrow}\isanewline}%
\SNIP{definition:deref-oidBrakeSystem-1}{%
\ \ \ \ \ \ \ \ \ \ \ \ \ \ \ \ \ \ \ \ \ \ \ \ \ \ \ \ \ \ \ \ \ \ \ \ {\isacharparenleft}{\kern0pt}{\isasymT}\isactrlsub B\isactrlsub r\isactrlsub a\isactrlsub k\isactrlsub e\isactrlsub S\isactrlsub y\isactrlsub s\isactrlsub t\isactrlsub e\isactrlsub m\ {\isasymRightarrow}\ {\isacharparenleft}{\kern0pt}{\isasymAA}{\isacharcomma}{\kern0pt}\ {\isacharprime}{\kern0pt}{\isasymalpha}{\isacharcolon}{\kern0pt}{\isacharcolon}{\kern0pt}null{\isacharparenright}{\kern0pt}\ val{\isacharparenright}{\kern0pt}\ {\isasymRightarrow}\isanewline}%
\SNIP{definition:deref-oidBrakeSystem-2}{%
\ \ \ \ \ \ \ \ \ \ \ \ \ \ \ \ \ \ \ \ \ \ \ \ \ \ \ \ \ \ \ \ \ \ \ \ oid\ {\isasymRightarrow}\ {\isacharparenleft}{\kern0pt}{\isasymAA}{\isacharcomma}{\kern0pt}\ {\isacharprime}{\kern0pt}{\isasymalpha}{\isacharparenright}{\kern0pt}\ val{\isachardoublequoteclose}\ \isakeywordTWO{where}\isanewline}%
\SNIP{definition:deref-oidBrakeSystem-3}{%
\ \ {\isachardoublequoteopen}deref{\isacharunderscore}{\kern0pt}oid\isactrlsub B\isactrlsub r\isactrlsub a\isactrlsub k\isactrlsub e\isactrlsub S\isactrlsub y\isactrlsub s\isactrlsub t\isactrlsub e\isactrlsub m\ fst\isactrlsub s\isactrlsub n\isactrlsub d\ f\ oid\ {\isasymequiv}\ {\isacharparenleft}{\kern0pt}{\isasymlambda}\ {\isasymtau}\ {\isacharcolon}{\kern0pt}{\isacharcolon}{\kern0pt}\ {\isacharparenleft}{\kern0pt}{\isasymAA}\ st{\isacharparenright}{\kern0pt}{\isachardot}{\kern0pt}\isanewline}%
\SNIP{definition:deref-oidBrakeSystem-4}{%
\ \ \ \ \ \ case\ {\isacharparenleft}{\kern0pt}heap\ {\isacharparenleft}{\kern0pt}fst\isactrlsub s\isactrlsub n\isactrlsub d\ {\isasymtau}{\isacharparenright}{\kern0pt}{\isacharparenright}{\kern0pt}\ oid\ of\isanewline}%
\SNIP{definition:deref-oidBrakeSystem-5}{%
\ \ \ \ \ \ \ \ {\isasymlfloor}in\isactrlsub B\isactrlsub r\isactrlsub a\isactrlsub k\isactrlsub e\isactrlsub S\isactrlsub y\isactrlsub s\isactrlsub t\isactrlsub e\isactrlsub m\ obj{\isasymrfloor}\ {\isasymRightarrow}\ f\ obj\ {\isasymtau}\ {\isacharbar}{\kern0pt}\isanewline}%
\SNIP{definition:deref-oidBrakeSystem-6}{%
\ \ \ \ \ \ \ \ {\isacharunderscore}{\kern0pt}\ \ \ \ \ \ \ \ \ \ \ {\isasymRightarrow}\ invalid\ {\isasymtau}{\isacharparenright}{\kern0pt}{\isachardoublequoteclose}}%
\SNIP{definition:deref-oidBrakeComponent-0}{%
\setisabellecontext{Brake{\isacharunderscore}{\kern0pt}System}%
\isakeywordONE{definition}\isamarkupfalse%
\ deref{\isacharunderscore}{\kern0pt}oid\isactrlsub B\isactrlsub r\isactrlsub a\isactrlsub k\isactrlsub e\isactrlsub C\isactrlsub o\isactrlsub m\isactrlsub p\isactrlsub o\isactrlsub n\isactrlsub e\isactrlsub n\isactrlsub t\ {\isacharcolon}{\kern0pt}{\isacharcolon}{\kern0pt}\ {\isachardoublequoteopen}{\isacharparenleft}{\kern0pt}{\isacharparenleft}{\kern0pt}{\isasymAA}{\isacharcomma}{\kern0pt}\ {\isasymAA}\ state{\isacharparenright}{\kern0pt}\ val{\isacharparenright}{\kern0pt}\ {\isasymRightarrow}\isanewline}%
\SNIP{definition:deref-oidBrakeComponent-1}{%
\ \ \ \ \ \ \ \ \ \ \ \ \ \ \ \ \ \ \ \ \ \ \ \ \ \ \ \ \ \ \ \ \ \ \ \ \ \ {\isacharparenleft}{\kern0pt}{\isasymT}\isactrlsub B\isactrlsub r\isactrlsub a\isactrlsub k\isactrlsub e\isactrlsub C\isactrlsub o\isactrlsub m\isactrlsub p\isactrlsub o\isactrlsub n\isactrlsub e\isactrlsub n\isactrlsub t\ {\isasymRightarrow}\ {\isacharparenleft}{\kern0pt}{\isasymAA}{\isacharcomma}{\kern0pt}\ {\isacharprime}{\kern0pt}{\isasymalpha}{\isacharcolon}{\kern0pt}{\isacharcolon}{\kern0pt}null{\isacharparenright}{\kern0pt}\ val{\isacharparenright}{\kern0pt}\ {\isasymRightarrow}\isanewline}%
\SNIP{definition:deref-oidBrakeComponent-2}{%
\ \ \ \ \ \ \ \ \ \ \ \ \ \ \ \ \ \ \ \ \ \ \ \ \ \ \ \ \ \ \ \ \ \ \ \ \ \ oid\ {\isasymRightarrow}\ {\isacharparenleft}{\kern0pt}{\isasymAA}{\isacharcomma}{\kern0pt}\ {\isacharprime}{\kern0pt}{\isasymalpha}{\isacharparenright}{\kern0pt}\ val{\isachardoublequoteclose}\ \isakeywordTWO{where}\isanewline}%
\SNIP{definition:deref-oidBrakeComponent-3}{%
\ \ {\isachardoublequoteopen}deref{\isacharunderscore}{\kern0pt}oid\isactrlsub B\isactrlsub r\isactrlsub a\isactrlsub k\isactrlsub e\isactrlsub C\isactrlsub o\isactrlsub m\isactrlsub p\isactrlsub o\isactrlsub n\isactrlsub e\isactrlsub n\isactrlsub t\ fst\isactrlsub s\isactrlsub n\isactrlsub d\ f\ oid\ {\isasymequiv}\ {\isacharparenleft}{\kern0pt}{\isasymlambda}\ {\isasymtau}\ {\isacharcolon}{\kern0pt}{\isacharcolon}{\kern0pt}\ {\isacharparenleft}{\kern0pt}{\isasymAA}\ st{\isacharparenright}{\kern0pt}{\isachardot}{\kern0pt}\isanewline}%
\SNIP{definition:deref-oidBrakeComponent-4}{%
\ \ \ \ \ \ case\ {\isacharparenleft}{\kern0pt}heap\ {\isacharparenleft}{\kern0pt}fst\isactrlsub s\isactrlsub n\isactrlsub d\ {\isasymtau}{\isacharparenright}{\kern0pt}{\isacharparenright}{\kern0pt}\ oid\ of\isanewline}%
\SNIP{definition:deref-oidBrakeComponent-5}{%
\ \ \ \ \ \ \ \ {\isasymlfloor}in\isactrlsub B\isactrlsub r\isactrlsub a\isactrlsub k\isactrlsub e\isactrlsub C\isactrlsub o\isactrlsub m\isactrlsub p\isactrlsub o\isactrlsub n\isactrlsub e\isactrlsub n\isactrlsub t\ obj{\isasymrfloor}\ {\isasymRightarrow}\ f\ obj\ {\isasymtau}\ {\isacharbar}{\kern0pt}\isanewline}%
\SNIP{definition:deref-oidBrakeComponent-6}{%
\ \ \ \ \ \ \ \ {\isacharunderscore}{\kern0pt}\ \ \ \ \ \ \ \ \ \ \ {\isasymRightarrow}\ invalid\ {\isasymtau}{\isacharparenright}{\kern0pt}{\isachardoublequoteclose}}%
\SNIP{definition:deref-oidABSSensor-0}{%
\setisabellecontext{Brake{\isacharunderscore}{\kern0pt}System}%
\isakeywordONE{definition}\isamarkupfalse%
\ deref{\isacharunderscore}{\kern0pt}oid\isactrlsub A\isactrlsub B\isactrlsub S\isactrlsub S\isactrlsub e\isactrlsub n\isactrlsub s\isactrlsub o\isactrlsub r\ {\isacharcolon}{\kern0pt}{\isacharcolon}{\kern0pt}\ {\isachardoublequoteopen}{\isacharparenleft}{\kern0pt}{\isacharparenleft}{\kern0pt}{\isasymAA}{\isacharcomma}{\kern0pt}\ {\isasymAA}\ state{\isacharparenright}{\kern0pt}\ val{\isacharparenright}{\kern0pt}\ {\isasymRightarrow}\isanewline}%
\SNIP{definition:deref-oidABSSensor-1}{%
\ \ \ \ \ \ \ \ \ \ \ \ \ \ \ \ \ \ \ \ \ \ \ \ \ \ \ \ \ \ \ \ \ \ {\isacharparenleft}{\kern0pt}{\isasymT}\isactrlsub A\isactrlsub B\isactrlsub S\isactrlsub S\isactrlsub e\isactrlsub n\isactrlsub s\isactrlsub o\isactrlsub r\ {\isasymRightarrow}\ {\isacharparenleft}{\kern0pt}{\isasymAA}{\isacharcomma}{\kern0pt}\ {\isacharprime}{\kern0pt}{\isasymalpha}{\isacharcolon}{\kern0pt}{\isacharcolon}{\kern0pt}null{\isacharparenright}{\kern0pt}\ val{\isacharparenright}{\kern0pt}\ {\isasymRightarrow}\isanewline}%
\SNIP{definition:deref-oidABSSensor-2}{%
\ \ \ \ \ \ \ \ \ \ \ \ \ \ \ \ \ \ \ \ \ \ \ \ \ \ \ \ \ \ \ \ \ \ oid\ {\isasymRightarrow}\ {\isacharparenleft}{\kern0pt}{\isasymAA}{\isacharcomma}{\kern0pt}\ {\isacharprime}{\kern0pt}{\isasymalpha}{\isacharparenright}{\kern0pt}\ val{\isachardoublequoteclose}\ \isakeywordTWO{where}\isanewline}%
\SNIP{definition:deref-oidABSSensor-3}{%
\ \ {\isachardoublequoteopen}deref{\isacharunderscore}{\kern0pt}oid\isactrlsub A\isactrlsub B\isactrlsub S\isactrlsub S\isactrlsub e\isactrlsub n\isactrlsub s\isactrlsub o\isactrlsub r\ fst\isactrlsub s\isactrlsub n\isactrlsub d\ f\ oid\ {\isasymequiv}\ {\isacharparenleft}{\kern0pt}{\isasymlambda}\ {\isasymtau}\ {\isacharcolon}{\kern0pt}{\isacharcolon}{\kern0pt}\ {\isacharparenleft}{\kern0pt}{\isasymAA}\ st{\isacharparenright}{\kern0pt}{\isachardot}{\kern0pt}\isanewline}%
\SNIP{definition:deref-oidABSSensor-4}{%
\ \ \ \ \ \ case\ {\isacharparenleft}{\kern0pt}heap\ {\isacharparenleft}{\kern0pt}fst\isactrlsub s\isactrlsub n\isactrlsub d\ {\isasymtau}{\isacharparenright}{\kern0pt}{\isacharparenright}{\kern0pt}\ oid\ of\isanewline}%
\SNIP{definition:deref-oidABSSensor-5}{%
\ \ \ \ \ \ \ \ {\isasymlfloor}in\isactrlsub A\isactrlsub B\isactrlsub S\isactrlsub S\isactrlsub e\isactrlsub n\isactrlsub s\isactrlsub o\isactrlsub r\ obj{\isasymrfloor}\ {\isasymRightarrow}\ f\ obj\ {\isasymtau}\ {\isacharbar}{\kern0pt}\isanewline}%
\SNIP{definition:deref-oidABSSensor-6}{%
\ \ \ \ \ \ \ \ {\isacharunderscore}{\kern0pt}\ \ \ \ \ \ \ \ \ \ \ {\isasymRightarrow}\ invalid\ {\isasymtau}{\isacharparenright}{\kern0pt}{\isachardoublequoteclose}}%
\SNIP{definition:deref-oidBrakeCaliper-0}{%
\setisabellecontext{Brake{\isacharunderscore}{\kern0pt}System}%
\isakeywordONE{definition}\isamarkupfalse%
\ deref{\isacharunderscore}{\kern0pt}oid\isactrlsub B\isactrlsub r\isactrlsub a\isactrlsub k\isactrlsub e\isactrlsub C\isactrlsub a\isactrlsub l\isactrlsub i\isactrlsub p\isactrlsub e\isactrlsub r\ {\isacharcolon}{\kern0pt}{\isacharcolon}{\kern0pt}\ {\isachardoublequoteopen}{\isacharparenleft}{\kern0pt}{\isacharparenleft}{\kern0pt}{\isasymAA}{\isacharcomma}{\kern0pt}\ {\isasymAA}\ state{\isacharparenright}{\kern0pt}\ val{\isacharparenright}{\kern0pt}\ {\isasymRightarrow}\isanewline}%
\SNIP{definition:deref-oidBrakeCaliper-1}{%
\ \ \ \ \ \ \ \ \ \ \ \ \ \ \ \ \ \ \ \ \ \ \ \ \ \ \ \ \ \ \ \ \ \ \ \ {\isacharparenleft}{\kern0pt}{\isasymT}\isactrlsub B\isactrlsub r\isactrlsub a\isactrlsub k\isactrlsub e\isactrlsub C\isactrlsub a\isactrlsub l\isactrlsub i\isactrlsub p\isactrlsub e\isactrlsub r\ {\isasymRightarrow}\ {\isacharparenleft}{\kern0pt}{\isasymAA}{\isacharcomma}{\kern0pt}\ {\isacharprime}{\kern0pt}{\isasymalpha}{\isacharcolon}{\kern0pt}{\isacharcolon}{\kern0pt}null{\isacharparenright}{\kern0pt}\ val{\isacharparenright}{\kern0pt}\ {\isasymRightarrow}\isanewline}%
\SNIP{definition:deref-oidBrakeCaliper-2}{%
\ \ \ \ \ \ \ \ \ \ \ \ \ \ \ \ \ \ \ \ \ \ \ \ \ \ \ \ \ \ \ \ \ \ \ \ oid\ {\isasymRightarrow}\ {\isacharparenleft}{\kern0pt}{\isasymAA}{\isacharcomma}{\kern0pt}\ {\isacharprime}{\kern0pt}{\isasymalpha}{\isacharparenright}{\kern0pt}\ val{\isachardoublequoteclose}\ \isakeywordTWO{where}\isanewline}%
\SNIP{definition:deref-oidBrakeCaliper-3}{%
\ \ {\isachardoublequoteopen}deref{\isacharunderscore}{\kern0pt}oid\isactrlsub B\isactrlsub r\isactrlsub a\isactrlsub k\isactrlsub e\isactrlsub C\isactrlsub a\isactrlsub l\isactrlsub i\isactrlsub p\isactrlsub e\isactrlsub r\ fst\isactrlsub s\isactrlsub n\isactrlsub d\ f\ oid\ {\isasymequiv}\ {\isacharparenleft}{\kern0pt}{\isasymlambda}\ {\isasymtau}\ {\isacharcolon}{\kern0pt}{\isacharcolon}{\kern0pt}\ {\isacharparenleft}{\kern0pt}{\isasymAA}\ st{\isacharparenright}{\kern0pt}{\isachardot}{\kern0pt}\isanewline}%
\SNIP{definition:deref-oidBrakeCaliper-4}{%
\ \ \ \ \ \ case\ {\isacharparenleft}{\kern0pt}heap\ {\isacharparenleft}{\kern0pt}fst\isactrlsub s\isactrlsub n\isactrlsub d\ {\isasymtau}{\isacharparenright}{\kern0pt}{\isacharparenright}{\kern0pt}\ oid\ of\isanewline}%
\SNIP{definition:deref-oidBrakeCaliper-5}{%
\ \ \ \ \ \ \ \ {\isasymlfloor}in\isactrlsub B\isactrlsub r\isactrlsub a\isactrlsub k\isactrlsub e\isactrlsub C\isactrlsub a\isactrlsub l\isactrlsub i\isactrlsub p\isactrlsub e\isactrlsub r\ obj{\isasymrfloor}\ {\isasymRightarrow}\ f\ obj\ {\isasymtau}\ {\isacharbar}{\kern0pt}\isanewline}%
\SNIP{definition:deref-oidBrakeCaliper-6}{%
\ \ \ \ \ \ \ \ {\isacharunderscore}{\kern0pt}\ \ \ \ \ \ \ \ \ \ \ {\isasymRightarrow}\ invalid\ {\isasymtau}{\isacharparenright}{\kern0pt}{\isachardoublequoteclose}}%
\SNIP{definition:deref-oidBrakeHose-0}{%
\setisabellecontext{Brake{\isacharunderscore}{\kern0pt}System}%
\isakeywordONE{definition}\isamarkupfalse%
\ deref{\isacharunderscore}{\kern0pt}oid\isactrlsub B\isactrlsub r\isactrlsub a\isactrlsub k\isactrlsub e\isactrlsub H\isactrlsub o\isactrlsub s\isactrlsub e\ {\isacharcolon}{\kern0pt}{\isacharcolon}{\kern0pt}\ {\isachardoublequoteopen}{\isacharparenleft}{\kern0pt}{\isacharparenleft}{\kern0pt}{\isasymAA}{\isacharcomma}{\kern0pt}\ {\isasymAA}\ state{\isacharparenright}{\kern0pt}\ val{\isacharparenright}{\kern0pt}\ {\isasymRightarrow}\isanewline}%
\SNIP{definition:deref-oidBrakeHose-1}{%
\ \ \ \ \ \ \ \ \ \ \ \ \ \ \ \ \ \ \ \ \ \ \ \ \ \ \ \ \ \ \ \ \ \ {\isacharparenleft}{\kern0pt}{\isasymT}\isactrlsub B\isactrlsub r\isactrlsub a\isactrlsub k\isactrlsub e\isactrlsub H\isactrlsub o\isactrlsub s\isactrlsub e\ {\isasymRightarrow}\ {\isacharparenleft}{\kern0pt}{\isasymAA}{\isacharcomma}{\kern0pt}\ {\isacharprime}{\kern0pt}{\isasymalpha}{\isacharcolon}{\kern0pt}{\isacharcolon}{\kern0pt}null{\isacharparenright}{\kern0pt}\ val{\isacharparenright}{\kern0pt}\ {\isasymRightarrow}\isanewline}%
\SNIP{definition:deref-oidBrakeHose-2}{%
\ \ \ \ \ \ \ \ \ \ \ \ \ \ \ \ \ \ \ \ \ \ \ \ \ \ \ \ \ \ \ \ \ \ oid\ {\isasymRightarrow}\ {\isacharparenleft}{\kern0pt}{\isasymAA}{\isacharcomma}{\kern0pt}\ {\isacharprime}{\kern0pt}{\isasymalpha}{\isacharparenright}{\kern0pt}\ val{\isachardoublequoteclose}\ \isakeywordTWO{where}\isanewline}%
\SNIP{definition:deref-oidBrakeHose-3}{%
\ \ {\isachardoublequoteopen}deref{\isacharunderscore}{\kern0pt}oid\isactrlsub B\isactrlsub r\isactrlsub a\isactrlsub k\isactrlsub e\isactrlsub H\isactrlsub o\isactrlsub s\isactrlsub e\ fst\isactrlsub s\isactrlsub n\isactrlsub d\ f\ oid\ {\isasymequiv}\ {\isacharparenleft}{\kern0pt}{\isasymlambda}\ {\isasymtau}\ {\isacharcolon}{\kern0pt}{\isacharcolon}{\kern0pt}\ {\isacharparenleft}{\kern0pt}{\isasymAA}\ st{\isacharparenright}{\kern0pt}{\isachardot}{\kern0pt}\isanewline}%
\SNIP{definition:deref-oidBrakeHose-4}{%
\ \ \ \ \ \ case\ {\isacharparenleft}{\kern0pt}heap\ {\isacharparenleft}{\kern0pt}fst\isactrlsub s\isactrlsub n\isactrlsub d\ {\isasymtau}{\isacharparenright}{\kern0pt}{\isacharparenright}{\kern0pt}\ oid\ of\isanewline}%
\SNIP{definition:deref-oidBrakeHose-5}{%
\ \ \ \ \ \ \ \ {\isasymlfloor}in\isactrlsub B\isactrlsub r\isactrlsub a\isactrlsub k\isactrlsub e\isactrlsub H\isactrlsub o\isactrlsub s\isactrlsub e\ obj{\isasymrfloor}\ {\isasymRightarrow}\ f\ obj\ {\isasymtau}\ {\isacharbar}{\kern0pt}\isanewline}%
\SNIP{definition:deref-oidBrakeHose-6}{%
\ \ \ \ \ \ \ \ {\isacharunderscore}{\kern0pt}\ \ \ \ \ \ \ \ \ \ \ {\isasymRightarrow}\ invalid\ {\isasymtau}{\isacharparenright}{\kern0pt}{\isachardoublequoteclose}}%
\SNIP{definition:deref-oidBrakeDisk-0}{%
\setisabellecontext{Brake{\isacharunderscore}{\kern0pt}System}%
\isakeywordONE{definition}\isamarkupfalse%
\ deref{\isacharunderscore}{\kern0pt}oid\isactrlsub B\isactrlsub r\isactrlsub a\isactrlsub k\isactrlsub e\isactrlsub D\isactrlsub i\isactrlsub s\isactrlsub k\ {\isacharcolon}{\kern0pt}{\isacharcolon}{\kern0pt}\ {\isachardoublequoteopen}{\isacharparenleft}{\kern0pt}{\isacharparenleft}{\kern0pt}{\isasymAA}{\isacharcomma}{\kern0pt}\ {\isasymAA}\ state{\isacharparenright}{\kern0pt}\ val{\isacharparenright}{\kern0pt}\ {\isasymRightarrow}\isanewline}%
\SNIP{definition:deref-oidBrakeDisk-1}{%
\ \ \ \ \ \ \ \ \ \ \ \ \ \ \ \ \ \ \ \ \ \ \ \ \ \ \ \ \ \ \ \ \ \ {\isacharparenleft}{\kern0pt}{\isasymT}\isactrlsub B\isactrlsub r\isactrlsub a\isactrlsub k\isactrlsub e\isactrlsub D\isactrlsub i\isactrlsub s\isactrlsub k\ {\isasymRightarrow}\ {\isacharparenleft}{\kern0pt}{\isasymAA}{\isacharcomma}{\kern0pt}\ {\isacharprime}{\kern0pt}{\isasymalpha}{\isacharcolon}{\kern0pt}{\isacharcolon}{\kern0pt}null{\isacharparenright}{\kern0pt}\ val{\isacharparenright}{\kern0pt}\ {\isasymRightarrow}\isanewline}%
\SNIP{definition:deref-oidBrakeDisk-2}{%
\ \ \ \ \ \ \ \ \ \ \ \ \ \ \ \ \ \ \ \ \ \ \ \ \ \ \ \ \ \ \ \ \ \ oid\ {\isasymRightarrow}\ {\isacharparenleft}{\kern0pt}{\isasymAA}{\isacharcomma}{\kern0pt}\ {\isacharprime}{\kern0pt}{\isasymalpha}{\isacharparenright}{\kern0pt}\ val{\isachardoublequoteclose}\ \isakeywordTWO{where}\isanewline}%
\SNIP{definition:deref-oidBrakeDisk-3}{%
\ \ {\isachardoublequoteopen}deref{\isacharunderscore}{\kern0pt}oid\isactrlsub B\isactrlsub r\isactrlsub a\isactrlsub k\isactrlsub e\isactrlsub D\isactrlsub i\isactrlsub s\isactrlsub k\ fst\isactrlsub s\isactrlsub n\isactrlsub d\ f\ oid\ {\isasymequiv}\ {\isacharparenleft}{\kern0pt}{\isasymlambda}\ {\isasymtau}\ {\isacharcolon}{\kern0pt}{\isacharcolon}{\kern0pt}\ {\isacharparenleft}{\kern0pt}{\isasymAA}\ st{\isacharparenright}{\kern0pt}{\isachardot}{\kern0pt}\isanewline}%
\SNIP{definition:deref-oidBrakeDisk-4}{%
\ \ \ \ \ \ case\ {\isacharparenleft}{\kern0pt}heap\ {\isacharparenleft}{\kern0pt}fst\isactrlsub s\isactrlsub n\isactrlsub d\ {\isasymtau}{\isacharparenright}{\kern0pt}{\isacharparenright}{\kern0pt}\ oid\ of\isanewline}%
\SNIP{definition:deref-oidBrakeDisk-5}{%
\ \ \ \ \ \ \ \ {\isasymlfloor}in\isactrlsub B\isactrlsub r\isactrlsub a\isactrlsub k\isactrlsub e\isactrlsub D\isactrlsub i\isactrlsub s\isactrlsub k\ obj{\isasymrfloor}\ {\isasymRightarrow}\ f\ obj\ {\isasymtau}\ {\isacharbar}{\kern0pt}\isanewline}%
\SNIP{definition:deref-oidBrakeDisk-6}{%
\ \ \ \ \ \ \ \ {\isacharunderscore}{\kern0pt}\ \ \ \ \ \ \ \ \ \ \ {\isasymRightarrow}\ invalid\ {\isasymtau}{\isacharparenright}{\kern0pt}{\isachardoublequoteclose}}%
\SNIP{definition:deref-oidBrakePad-0}{%
\setisabellecontext{Brake{\isacharunderscore}{\kern0pt}System}%
\isakeywordONE{definition}\isamarkupfalse%
\ deref{\isacharunderscore}{\kern0pt}oid\isactrlsub B\isactrlsub r\isactrlsub a\isactrlsub k\isactrlsub e\isactrlsub P\isactrlsub a\isactrlsub d\ {\isacharcolon}{\kern0pt}{\isacharcolon}{\kern0pt}\ {\isachardoublequoteopen}{\isacharparenleft}{\kern0pt}{\isacharparenleft}{\kern0pt}{\isasymAA}{\isacharcomma}{\kern0pt}\ {\isasymAA}\ state{\isacharparenright}{\kern0pt}\ val{\isacharparenright}{\kern0pt}\ {\isasymRightarrow}\isanewline}%
\SNIP{definition:deref-oidBrakePad-1}{%
\ \ \ \ \ \ \ \ \ \ \ \ \ \ \ \ \ \ \ \ \ \ \ \ \ \ \ \ \ \ \ \ \ \ {\isacharparenleft}{\kern0pt}{\isasymT}\isactrlsub B\isactrlsub r\isactrlsub a\isactrlsub k\isactrlsub e\isactrlsub P\isactrlsub a\isactrlsub d\ {\isasymRightarrow}\ {\isacharparenleft}{\kern0pt}{\isasymAA}{\isacharcomma}{\kern0pt}\ {\isacharprime}{\kern0pt}{\isasymalpha}{\isacharcolon}{\kern0pt}{\isacharcolon}{\kern0pt}null{\isacharparenright}{\kern0pt}\ val{\isacharparenright}{\kern0pt}\ {\isasymRightarrow}\isanewline}%
\SNIP{definition:deref-oidBrakePad-2}{%
\ \ \ \ \ \ \ \ \ \ \ \ \ \ \ \ \ \ \ \ \ \ \ \ \ \ \ \ \ \ \ \ \ \ oid\ {\isasymRightarrow}\ {\isacharparenleft}{\kern0pt}{\isasymAA}{\isacharcomma}{\kern0pt}\ {\isacharprime}{\kern0pt}{\isasymalpha}{\isacharparenright}{\kern0pt}\ val{\isachardoublequoteclose}\ \isakeywordTWO{where}\isanewline}%
\SNIP{definition:deref-oidBrakePad-3}{%
\ \ {\isachardoublequoteopen}deref{\isacharunderscore}{\kern0pt}oid\isactrlsub B\isactrlsub r\isactrlsub a\isactrlsub k\isactrlsub e\isactrlsub P\isactrlsub a\isactrlsub d\ fst\isactrlsub s\isactrlsub n\isactrlsub d\ f\ oid\ {\isasymequiv}\ {\isacharparenleft}{\kern0pt}{\isasymlambda}\ {\isasymtau}\ {\isacharcolon}{\kern0pt}{\isacharcolon}{\kern0pt}\ {\isacharparenleft}{\kern0pt}{\isasymAA}\ st{\isacharparenright}{\kern0pt}{\isachardot}{\kern0pt}\isanewline}%
\SNIP{definition:deref-oidBrakePad-4}{%
\ \ \ \ \ \ case\ {\isacharparenleft}{\kern0pt}heap\ {\isacharparenleft}{\kern0pt}fst\isactrlsub s\isactrlsub n\isactrlsub d\ {\isasymtau}{\isacharparenright}{\kern0pt}{\isacharparenright}{\kern0pt}\ oid\ of\isanewline}%
\SNIP{definition:deref-oidBrakePad-5}{%
\ \ \ \ \ \ \ \ {\isasymlfloor}in\isactrlsub B\isactrlsub r\isactrlsub a\isactrlsub k\isactrlsub e\isactrlsub P\isactrlsub a\isactrlsub d\ obj{\isasymrfloor}\ {\isasymRightarrow}\ f\ obj\ {\isasymtau}\ {\isacharbar}{\kern0pt}\isanewline}%
\SNIP{definition:deref-oidBrakePad-6}{%
\ \ \ \ \ \ \ \ {\isacharunderscore}{\kern0pt}\ \ \ \ \ \ \ \ \ \ \ {\isasymRightarrow}\ invalid\ {\isasymtau}{\isacharparenright}{\kern0pt}{\isachardoublequoteclose}}%
\SNIP{definition:deref-oidCAD-Model-0}{%
\setisabellecontext{Brake{\isacharunderscore}{\kern0pt}System}%
\isakeywordONE{definition}\isamarkupfalse%
\ deref{\isacharunderscore}{\kern0pt}oid\isactrlsub C\isactrlsub A\isactrlsub D\isactrlsub {\isacharunderscore}{\kern0pt}\isactrlsub M\isactrlsub o\isactrlsub d\isactrlsub e\isactrlsub l\ {\isacharcolon}{\kern0pt}{\isacharcolon}{\kern0pt}\ {\isachardoublequoteopen}{\isacharparenleft}{\kern0pt}{\isacharparenleft}{\kern0pt}{\isasymAA}{\isacharcomma}{\kern0pt}\ {\isasymAA}\ state{\isacharparenright}{\kern0pt}\ val{\isacharparenright}{\kern0pt}\ {\isasymRightarrow}\isanewline}%
\SNIP{definition:deref-oidCAD-Model-1}{%
\ \ \ \ \ \ \ \ \ \ \ \ \ \ \ \ \ \ \ \ \ \ \ \ \ \ \ \ \ \ \ \ \ \ {\isacharparenleft}{\kern0pt}{\isasymT}\isactrlsub C\isactrlsub A\isactrlsub D\isactrlsub {\isacharunderscore}{\kern0pt}\isactrlsub M\isactrlsub o\isactrlsub d\isactrlsub e\isactrlsub l\ {\isasymRightarrow}\ {\isacharparenleft}{\kern0pt}{\isasymAA}{\isacharcomma}{\kern0pt}\ {\isacharprime}{\kern0pt}{\isasymalpha}{\isacharcolon}{\kern0pt}{\isacharcolon}{\kern0pt}null{\isacharparenright}{\kern0pt}\ val{\isacharparenright}{\kern0pt}\ {\isasymRightarrow}\isanewline}%
\SNIP{definition:deref-oidCAD-Model-2}{%
\ \ \ \ \ \ \ \ \ \ \ \ \ \ \ \ \ \ \ \ \ \ \ \ \ \ \ \ \ \ \ \ \ \ oid\ {\isasymRightarrow}\ {\isacharparenleft}{\kern0pt}{\isasymAA}{\isacharcomma}{\kern0pt}\ {\isacharprime}{\kern0pt}{\isasymalpha}{\isacharparenright}{\kern0pt}\ val{\isachardoublequoteclose}\ \isakeywordTWO{where}\isanewline}%
\SNIP{definition:deref-oidCAD-Model-3}{%
\ \ {\isachardoublequoteopen}deref{\isacharunderscore}{\kern0pt}oid\isactrlsub C\isactrlsub A\isactrlsub D\isactrlsub {\isacharunderscore}{\kern0pt}\isactrlsub M\isactrlsub o\isactrlsub d\isactrlsub e\isactrlsub l\ fst\isactrlsub s\isactrlsub n\isactrlsub d\ f\ oid\ {\isasymequiv}\ {\isacharparenleft}{\kern0pt}{\isasymlambda}\ {\isasymtau}\ {\isacharcolon}{\kern0pt}{\isacharcolon}{\kern0pt}\ {\isacharparenleft}{\kern0pt}{\isasymAA}\ st{\isacharparenright}{\kern0pt}{\isachardot}{\kern0pt}\isanewline}%
\SNIP{definition:deref-oidCAD-Model-4}{%
\ \ \ \ \ \ case\ {\isacharparenleft}{\kern0pt}heap\ {\isacharparenleft}{\kern0pt}fst\isactrlsub s\isactrlsub n\isactrlsub d\ {\isasymtau}{\isacharparenright}{\kern0pt}{\isacharparenright}{\kern0pt}\ oid\ of\isanewline}%
\SNIP{definition:deref-oidCAD-Model-5}{%
\ \ \ \ \ \ \ \ {\isasymlfloor}in\isactrlsub C\isactrlsub A\isactrlsub D\isactrlsub {\isacharunderscore}{\kern0pt}\isactrlsub M\isactrlsub o\isactrlsub d\isactrlsub e\isactrlsub l\ obj{\isasymrfloor}\ {\isasymRightarrow}\ f\ obj\ {\isasymtau}\ {\isacharbar}{\kern0pt}\isanewline}%
\SNIP{definition:deref-oidCAD-Model-6}{%
\ \ \ \ \ \ \ \ {\isacharunderscore}{\kern0pt}\ \ \ \ \ \ \ \ \ \ \ {\isasymRightarrow}\ invalid\ {\isasymtau}{\isacharparenright}{\kern0pt}{\isachardoublequoteclose}}%
\SNIP{definition:deref-oidNamespace-0}{%
\setisabellecontext{Brake{\isacharunderscore}{\kern0pt}System}%
\isakeywordONE{definition}\isamarkupfalse%
\ deref{\isacharunderscore}{\kern0pt}oid\isactrlsub N\isactrlsub a\isactrlsub m\isactrlsub e\isactrlsub s\isactrlsub p\isactrlsub a\isactrlsub c\isactrlsub e\ {\isacharcolon}{\kern0pt}{\isacharcolon}{\kern0pt}\ {\isachardoublequoteopen}{\isacharparenleft}{\kern0pt}{\isacharparenleft}{\kern0pt}{\isasymAA}{\isacharcomma}{\kern0pt}\ {\isasymAA}\ state{\isacharparenright}{\kern0pt}\ val{\isacharparenright}{\kern0pt}\ {\isasymRightarrow}\isanewline}%
\SNIP{definition:deref-oidNamespace-1}{%
\ \ \ \ \ \ \ \ \ \ \ \ \ \ \ \ \ \ \ \ \ \ \ \ \ \ \ \ \ \ \ \ \ \ {\isacharparenleft}{\kern0pt}{\isasymT}\isactrlsub N\isactrlsub a\isactrlsub m\isactrlsub e\isactrlsub s\isactrlsub p\isactrlsub a\isactrlsub c\isactrlsub e\ {\isasymRightarrow}\ {\isacharparenleft}{\kern0pt}{\isasymAA}{\isacharcomma}{\kern0pt}\ {\isacharprime}{\kern0pt}{\isasymalpha}{\isacharcolon}{\kern0pt}{\isacharcolon}{\kern0pt}null{\isacharparenright}{\kern0pt}\ val{\isacharparenright}{\kern0pt}\ {\isasymRightarrow}\isanewline}%
\SNIP{definition:deref-oidNamespace-2}{%
\ \ \ \ \ \ \ \ \ \ \ \ \ \ \ \ \ \ \ \ \ \ \ \ \ \ \ \ \ \ \ \ \ \ oid\ {\isasymRightarrow}\ {\isacharparenleft}{\kern0pt}{\isasymAA}{\isacharcomma}{\kern0pt}\ {\isacharprime}{\kern0pt}{\isasymalpha}{\isacharparenright}{\kern0pt}\ val{\isachardoublequoteclose}\ \isakeywordTWO{where}\isanewline}%
\SNIP{definition:deref-oidNamespace-3}{%
\ \ {\isachardoublequoteopen}deref{\isacharunderscore}{\kern0pt}oid\isactrlsub N\isactrlsub a\isactrlsub m\isactrlsub e\isactrlsub s\isactrlsub p\isactrlsub a\isactrlsub c\isactrlsub e\ fst\isactrlsub s\isactrlsub n\isactrlsub d\ f\ oid\ {\isasymequiv}\ {\isacharparenleft}{\kern0pt}{\isasymlambda}\ {\isasymtau}\ {\isacharcolon}{\kern0pt}{\isacharcolon}{\kern0pt}\ {\isacharparenleft}{\kern0pt}{\isasymAA}\ st{\isacharparenright}{\kern0pt}{\isachardot}{\kern0pt}\isanewline}%
\SNIP{definition:deref-oidNamespace-4}{%
\ \ \ \ \ \ case\ {\isacharparenleft}{\kern0pt}heap\ {\isacharparenleft}{\kern0pt}fst\isactrlsub s\isactrlsub n\isactrlsub d\ {\isasymtau}{\isacharparenright}{\kern0pt}{\isacharparenright}{\kern0pt}\ oid\ of\isanewline}%
\SNIP{definition:deref-oidNamespace-5}{%
\ \ \ \ \ \ \ \ {\isasymlfloor}in\isactrlsub N\isactrlsub a\isactrlsub m\isactrlsub e\isactrlsub s\isactrlsub p\isactrlsub a\isactrlsub c\isactrlsub e\ obj{\isasymrfloor}\ {\isasymRightarrow}\ f\ obj\ {\isasymtau}\ {\isacharbar}{\kern0pt}\isanewline}%
\SNIP{definition:deref-oidNamespace-6}{%
\ \ \ \ \ \ \ \ {\isacharunderscore}{\kern0pt}\ \ \ \ \ \ \ \ \ \ \ {\isasymRightarrow}\ invalid\ {\isasymtau}{\isacharparenright}{\kern0pt}{\isachardoublequoteclose}}%
\SNIP{definition:deref-oidParameter-0}{%
\setisabellecontext{Brake{\isacharunderscore}{\kern0pt}System}%
\isakeywordONE{definition}\isamarkupfalse%
\ deref{\isacharunderscore}{\kern0pt}oid\isactrlsub P\isactrlsub a\isactrlsub r\isactrlsub a\isactrlsub m\isactrlsub e\isactrlsub t\isactrlsub e\isactrlsub r\ {\isacharcolon}{\kern0pt}{\isacharcolon}{\kern0pt}\ {\isachardoublequoteopen}{\isacharparenleft}{\kern0pt}{\isacharparenleft}{\kern0pt}{\isasymAA}{\isacharcomma}{\kern0pt}\ {\isasymAA}\ state{\isacharparenright}{\kern0pt}\ val{\isacharparenright}{\kern0pt}\ {\isasymRightarrow}\isanewline}%
\SNIP{definition:deref-oidParameter-1}{%
\ \ \ \ \ \ \ \ \ \ \ \ \ \ \ \ \ \ \ \ \ \ \ \ \ \ \ \ \ \ \ \ \ \ {\isacharparenleft}{\kern0pt}{\isasymT}\isactrlsub P\isactrlsub a\isactrlsub r\isactrlsub a\isactrlsub m\isactrlsub e\isactrlsub t\isactrlsub e\isactrlsub r\ {\isasymRightarrow}\ {\isacharparenleft}{\kern0pt}{\isasymAA}{\isacharcomma}{\kern0pt}\ {\isacharprime}{\kern0pt}{\isasymalpha}{\isacharcolon}{\kern0pt}{\isacharcolon}{\kern0pt}null{\isacharparenright}{\kern0pt}\ val{\isacharparenright}{\kern0pt}\ {\isasymRightarrow}\isanewline}%
\SNIP{definition:deref-oidParameter-2}{%
\ \ \ \ \ \ \ \ \ \ \ \ \ \ \ \ \ \ \ \ \ \ \ \ \ \ \ \ \ \ \ \ \ \ oid\ {\isasymRightarrow}\ {\isacharparenleft}{\kern0pt}{\isasymAA}{\isacharcomma}{\kern0pt}\ {\isacharprime}{\kern0pt}{\isasymalpha}{\isacharparenright}{\kern0pt}\ val{\isachardoublequoteclose}\ \isakeywordTWO{where}\isanewline}%
\SNIP{definition:deref-oidParameter-3}{%
\ \ {\isachardoublequoteopen}deref{\isacharunderscore}{\kern0pt}oid\isactrlsub P\isactrlsub a\isactrlsub r\isactrlsub a\isactrlsub m\isactrlsub e\isactrlsub t\isactrlsub e\isactrlsub r\ fst\isactrlsub s\isactrlsub n\isactrlsub d\ f\ oid\ {\isasymequiv}\ {\isacharparenleft}{\kern0pt}{\isasymlambda}\ {\isasymtau}\ {\isacharcolon}{\kern0pt}{\isacharcolon}{\kern0pt}\ {\isacharparenleft}{\kern0pt}{\isasymAA}\ st{\isacharparenright}{\kern0pt}{\isachardot}{\kern0pt}\isanewline}%
\SNIP{definition:deref-oidParameter-4}{%
\ \ \ \ \ \ case\ {\isacharparenleft}{\kern0pt}heap\ {\isacharparenleft}{\kern0pt}fst\isactrlsub s\isactrlsub n\isactrlsub d\ {\isasymtau}{\isacharparenright}{\kern0pt}{\isacharparenright}{\kern0pt}\ oid\ of\isanewline}%
\SNIP{definition:deref-oidParameter-5}{%
\ \ \ \ \ \ \ \ {\isasymlfloor}in\isactrlsub P\isactrlsub a\isactrlsub r\isactrlsub a\isactrlsub m\isactrlsub e\isactrlsub t\isactrlsub e\isactrlsub r\ obj{\isasymrfloor}\ {\isasymRightarrow}\ f\ obj\ {\isasymtau}\ {\isacharbar}{\kern0pt}\isanewline}%
\SNIP{definition:deref-oidParameter-6}{%
\ \ \ \ \ \ \ \ {\isacharunderscore}{\kern0pt}\ \ \ \ \ \ \ \ \ \ \ {\isasymRightarrow}\ invalid\ {\isasymtau}{\isacharparenright}{\kern0pt}{\isachardoublequoteclose}}%
\SNIP{definition:deref-oidNumericParameter-0}{%
\setisabellecontext{Brake{\isacharunderscore}{\kern0pt}System}%
\isakeywordONE{definition}\isamarkupfalse%
\ deref{\isacharunderscore}{\kern0pt}oid\isactrlsub N\isactrlsub u\isactrlsub m\isactrlsub e\isactrlsub r\isactrlsub i\isactrlsub c\isactrlsub P\isactrlsub a\isactrlsub r\isactrlsub a\isactrlsub m\isactrlsub e\isactrlsub t\isactrlsub e\isactrlsub r\ {\isacharcolon}{\kern0pt}{\isacharcolon}{\kern0pt}\ {\isachardoublequoteopen}{\isacharparenleft}{\kern0pt}{\isacharparenleft}{\kern0pt}{\isasymAA}{\isacharcomma}{\kern0pt}\ {\isasymAA}\ state{\isacharparenright}{\kern0pt}\ val{\isacharparenright}{\kern0pt}\ {\isasymRightarrow}\isanewline}%
\SNIP{definition:deref-oidNumericParameter-1}{%
\ \ \ \ \ \ \ \ \ \ \ \ \ \ \ \ \ \ \ \ \ \ \ \ \ \ \ \ \ \ \ \ \ \ \ \ \ \ \ \ {\isacharparenleft}{\kern0pt}{\isasymT}\isactrlsub N\isactrlsub u\isactrlsub m\isactrlsub e\isactrlsub r\isactrlsub i\isactrlsub c\isactrlsub P\isactrlsub a\isactrlsub r\isactrlsub a\isactrlsub m\isactrlsub e\isactrlsub t\isactrlsub e\isactrlsub r\ {\isasymRightarrow}\ {\isacharparenleft}{\kern0pt}{\isasymAA}{\isacharcomma}{\kern0pt}\ {\isacharprime}{\kern0pt}{\isasymalpha}{\isacharcolon}{\kern0pt}{\isacharcolon}{\kern0pt}null{\isacharparenright}{\kern0pt}\ val{\isacharparenright}{\kern0pt}\ {\isasymRightarrow}\isanewline}%
\SNIP{definition:deref-oidNumericParameter-2}{%
\ \ \ \ \ \ \ \ \ \ \ \ \ \ \ \ \ \ \ \ \ \ \ \ \ \ \ \ \ \ \ \ \ \ \ \ \ \ \ \ oid\ {\isasymRightarrow}\ {\isacharparenleft}{\kern0pt}{\isasymAA}{\isacharcomma}{\kern0pt}\ {\isacharprime}{\kern0pt}{\isasymalpha}{\isacharparenright}{\kern0pt}\ val{\isachardoublequoteclose}\ \isakeywordTWO{where}\isanewline}%
\SNIP{definition:deref-oidNumericParameter-3}{%
\ \ {\isachardoublequoteopen}deref{\isacharunderscore}{\kern0pt}oid\isactrlsub N\isactrlsub u\isactrlsub m\isactrlsub e\isactrlsub r\isactrlsub i\isactrlsub c\isactrlsub P\isactrlsub a\isactrlsub r\isactrlsub a\isactrlsub m\isactrlsub e\isactrlsub t\isactrlsub e\isactrlsub r\ fst\isactrlsub s\isactrlsub n\isactrlsub d\ f\ oid\ {\isasymequiv}\ {\isacharparenleft}{\kern0pt}{\isasymlambda}\ {\isasymtau}\ {\isacharcolon}{\kern0pt}{\isacharcolon}{\kern0pt}\ {\isacharparenleft}{\kern0pt}{\isasymAA}\ st{\isacharparenright}{\kern0pt}{\isachardot}{\kern0pt}\isanewline}%
\SNIP{definition:deref-oidNumericParameter-4}{%
\ \ \ \ \ \ case\ {\isacharparenleft}{\kern0pt}heap\ {\isacharparenleft}{\kern0pt}fst\isactrlsub s\isactrlsub n\isactrlsub d\ {\isasymtau}{\isacharparenright}{\kern0pt}{\isacharparenright}{\kern0pt}\ oid\ of\isanewline}%
\SNIP{definition:deref-oidNumericParameter-5}{%
\ \ \ \ \ \ \ \ {\isasymlfloor}in\isactrlsub N\isactrlsub u\isactrlsub m\isactrlsub e\isactrlsub r\isactrlsub i\isactrlsub c\isactrlsub P\isactrlsub a\isactrlsub r\isactrlsub a\isactrlsub m\isactrlsub e\isactrlsub t\isactrlsub e\isactrlsub r\ obj{\isasymrfloor}\ {\isasymRightarrow}\ f\ obj\ {\isasymtau}\ {\isacharbar}{\kern0pt}\isanewline}%
\SNIP{definition:deref-oidNumericParameter-6}{%
\ \ \ \ \ \ \ \ {\isacharunderscore}{\kern0pt}\ \ \ \ \ \ \ \ \ \ \ {\isasymRightarrow}\ invalid\ {\isasymtau}{\isacharparenright}{\kern0pt}{\isachardoublequoteclose}}%
\SNIP{definition:deref-oidStringParameter-0}{%
\setisabellecontext{Brake{\isacharunderscore}{\kern0pt}System}%
\isakeywordONE{definition}\isamarkupfalse%
\ deref{\isacharunderscore}{\kern0pt}oid\isactrlsub S\isactrlsub t\isactrlsub r\isactrlsub i\isactrlsub n\isactrlsub g\isactrlsub P\isactrlsub a\isactrlsub r\isactrlsub a\isactrlsub m\isactrlsub e\isactrlsub t\isactrlsub e\isactrlsub r\ {\isacharcolon}{\kern0pt}{\isacharcolon}{\kern0pt}\ {\isachardoublequoteopen}{\isacharparenleft}{\kern0pt}{\isacharparenleft}{\kern0pt}{\isasymAA}{\isacharcomma}{\kern0pt}\ {\isasymAA}\ state{\isacharparenright}{\kern0pt}\ val{\isacharparenright}{\kern0pt}\ {\isasymRightarrow}\isanewline}%
\SNIP{definition:deref-oidStringParameter-1}{%
\ \ \ \ \ \ \ \ \ \ \ \ \ \ \ \ \ \ \ \ \ \ \ \ \ \ \ \ \ \ \ \ \ \ \ \ \ \ \ \ {\isacharparenleft}{\kern0pt}{\isasymT}\isactrlsub S\isactrlsub t\isactrlsub r\isactrlsub i\isactrlsub n\isactrlsub g\isactrlsub P\isactrlsub a\isactrlsub r\isactrlsub a\isactrlsub m\isactrlsub e\isactrlsub t\isactrlsub e\isactrlsub r\ {\isasymRightarrow}\ {\isacharparenleft}{\kern0pt}{\isasymAA}{\isacharcomma}{\kern0pt}\ {\isacharprime}{\kern0pt}{\isasymalpha}{\isacharcolon}{\kern0pt}{\isacharcolon}{\kern0pt}null{\isacharparenright}{\kern0pt}\ val{\isacharparenright}{\kern0pt}\ {\isasymRightarrow}\isanewline}%
\SNIP{definition:deref-oidStringParameter-2}{%
\ \ \ \ \ \ \ \ \ \ \ \ \ \ \ \ \ \ \ \ \ \ \ \ \ \ \ \ \ \ \ \ \ \ \ \ \ \ \ \ oid\ {\isasymRightarrow}\ {\isacharparenleft}{\kern0pt}{\isasymAA}{\isacharcomma}{\kern0pt}\ {\isacharprime}{\kern0pt}{\isasymalpha}{\isacharparenright}{\kern0pt}\ val{\isachardoublequoteclose}\ \isakeywordTWO{where}\isanewline}%
\SNIP{definition:deref-oidStringParameter-3}{%
\ \ {\isachardoublequoteopen}deref{\isacharunderscore}{\kern0pt}oid\isactrlsub S\isactrlsub t\isactrlsub r\isactrlsub i\isactrlsub n\isactrlsub g\isactrlsub P\isactrlsub a\isactrlsub r\isactrlsub a\isactrlsub m\isactrlsub e\isactrlsub t\isactrlsub e\isactrlsub r\ fst\isactrlsub s\isactrlsub n\isactrlsub d\ f\ oid\ {\isasymequiv}\ {\isacharparenleft}{\kern0pt}{\isasymlambda}\ {\isasymtau}\ {\isacharcolon}{\kern0pt}{\isacharcolon}{\kern0pt}\ {\isacharparenleft}{\kern0pt}{\isasymAA}\ st{\isacharparenright}{\kern0pt}{\isachardot}{\kern0pt}\isanewline}%
\SNIP{definition:deref-oidStringParameter-4}{%
\ \ \ \ \ \ case\ {\isacharparenleft}{\kern0pt}heap\ {\isacharparenleft}{\kern0pt}fst\isactrlsub s\isactrlsub n\isactrlsub d\ {\isasymtau}{\isacharparenright}{\kern0pt}{\isacharparenright}{\kern0pt}\ oid\ of\isanewline}%
\SNIP{definition:deref-oidStringParameter-5}{%
\ \ \ \ \ \ \ \ {\isasymlfloor}in\isactrlsub S\isactrlsub t\isactrlsub r\isactrlsub i\isactrlsub n\isactrlsub g\isactrlsub P\isactrlsub a\isactrlsub r\isactrlsub a\isactrlsub m\isactrlsub e\isactrlsub t\isactrlsub e\isactrlsub r\ obj{\isasymrfloor}\ {\isasymRightarrow}\ f\ obj\ {\isasymtau}\ {\isacharbar}{\kern0pt}\isanewline}%
\SNIP{definition:deref-oidStringParameter-6}{%
\ \ \ \ \ \ \ \ {\isacharunderscore}{\kern0pt}\ \ \ \ \ \ \ \ \ \ \ {\isasymRightarrow}\ invalid\ {\isasymtau}{\isacharparenright}{\kern0pt}{\isachardoublequoteclose}}%
\SNIP{definition:deref-oidBooleanParameter-0}{%
\setisabellecontext{Brake{\isacharunderscore}{\kern0pt}System}%
\isakeywordONE{definition}\isamarkupfalse%
\ deref{\isacharunderscore}{\kern0pt}oid\isactrlsub B\isactrlsub o\isactrlsub o\isactrlsub l\isactrlsub e\isactrlsub a\isactrlsub n\isactrlsub P\isactrlsub a\isactrlsub r\isactrlsub a\isactrlsub m\isactrlsub e\isactrlsub t\isactrlsub e\isactrlsub r\ {\isacharcolon}{\kern0pt}{\isacharcolon}{\kern0pt}\ {\isachardoublequoteopen}{\isacharparenleft}{\kern0pt}{\isacharparenleft}{\kern0pt}{\isasymAA}{\isacharcomma}{\kern0pt}\ {\isasymAA}\ state{\isacharparenright}{\kern0pt}\ val{\isacharparenright}{\kern0pt}\ {\isasymRightarrow}\isanewline}%
\SNIP{definition:deref-oidBooleanParameter-1}{%
\ \ \ \ \ \ \ \ \ \ \ \ \ \ \ \ \ \ \ \ \ \ \ \ \ \ \ \ \ \ \ \ \ \ \ \ \ \ \ \ {\isacharparenleft}{\kern0pt}{\isasymT}\isactrlsub B\isactrlsub o\isactrlsub o\isactrlsub l\isactrlsub e\isactrlsub a\isactrlsub n\isactrlsub P\isactrlsub a\isactrlsub r\isactrlsub a\isactrlsub m\isactrlsub e\isactrlsub t\isactrlsub e\isactrlsub r\ {\isasymRightarrow}\ {\isacharparenleft}{\kern0pt}{\isasymAA}{\isacharcomma}{\kern0pt}\ {\isacharprime}{\kern0pt}{\isasymalpha}{\isacharcolon}{\kern0pt}{\isacharcolon}{\kern0pt}null{\isacharparenright}{\kern0pt}\ val{\isacharparenright}{\kern0pt}\ {\isasymRightarrow}\isanewline}%
\SNIP{definition:deref-oidBooleanParameter-2}{%
\ \ \ \ \ \ \ \ \ \ \ \ \ \ \ \ \ \ \ \ \ \ \ \ \ \ \ \ \ \ \ \ \ \ \ \ \ \ \ \ oid\ {\isasymRightarrow}\ {\isacharparenleft}{\kern0pt}{\isasymAA}{\isacharcomma}{\kern0pt}\ {\isacharprime}{\kern0pt}{\isasymalpha}{\isacharparenright}{\kern0pt}\ val{\isachardoublequoteclose}\ \isakeywordTWO{where}\isanewline}%
\SNIP{definition:deref-oidBooleanParameter-3}{%
\ \ {\isachardoublequoteopen}deref{\isacharunderscore}{\kern0pt}oid\isactrlsub B\isactrlsub o\isactrlsub o\isactrlsub l\isactrlsub e\isactrlsub a\isactrlsub n\isactrlsub P\isactrlsub a\isactrlsub r\isactrlsub a\isactrlsub m\isactrlsub e\isactrlsub t\isactrlsub e\isactrlsub r\ fst\isactrlsub s\isactrlsub n\isactrlsub d\ f\ oid\ {\isasymequiv}\ {\isacharparenleft}{\kern0pt}{\isasymlambda}\ {\isasymtau}\ {\isacharcolon}{\kern0pt}{\isacharcolon}{\kern0pt}\ {\isacharparenleft}{\kern0pt}{\isasymAA}\ st{\isacharparenright}{\kern0pt}{\isachardot}{\kern0pt}\isanewline}%
\SNIP{definition:deref-oidBooleanParameter-4}{%
\ \ \ \ \ \ case\ {\isacharparenleft}{\kern0pt}heap\ {\isacharparenleft}{\kern0pt}fst\isactrlsub s\isactrlsub n\isactrlsub d\ {\isasymtau}{\isacharparenright}{\kern0pt}{\isacharparenright}{\kern0pt}\ oid\ of\isanewline}%
\SNIP{definition:deref-oidBooleanParameter-5}{%
\ \ \ \ \ \ \ \ {\isasymlfloor}in\isactrlsub B\isactrlsub o\isactrlsub o\isactrlsub l\isactrlsub e\isactrlsub a\isactrlsub n\isactrlsub P\isactrlsub a\isactrlsub r\isactrlsub a\isactrlsub m\isactrlsub e\isactrlsub t\isactrlsub e\isactrlsub r\ obj{\isasymrfloor}\ {\isasymRightarrow}\ f\ obj\ {\isasymtau}\ {\isacharbar}{\kern0pt}\isanewline}%
\SNIP{definition:deref-oidBooleanParameter-6}{%
\ \ \ \ \ \ \ \ {\isacharunderscore}{\kern0pt}\ \ \ \ \ \ \ \ \ \ \ {\isasymRightarrow}\ invalid\ {\isasymtau}{\isacharparenright}{\kern0pt}{\isachardoublequoteclose}}%
\SNIP{subsubsection:e69f14-0}{%
\setisabellecontext{Brake{\isacharunderscore}{\kern0pt}System}%
\isadelimdocument
\endisadelimdocument
\isatagdocument
Field Selectors\isamarkuptrue%
\endisatagdocument
\isadelimdocument
\endisadelimdocument
}%
\SNIP{definition:selectBrakeComponent------------------0}{%
\setisabellecontext{Brake{\isacharunderscore}{\kern0pt}System}%
\isakeywordONE{definition}\isamarkupfalse%
\ select\isactrlsub B\isactrlsub r\isactrlsub a\isactrlsub k\isactrlsub e\isactrlsub C\isactrlsub o\isactrlsub m\isactrlsub p\isactrlsub o\isactrlsub n\isactrlsub e\isactrlsub n\isactrlsub t{\isasymS}{\isasymP}{\isasymE}{\isasymC}{\isasymI}{\isasymF}{\isasymI}{\isasymC}{\isasymA}{\isasymT}{\isasymI}{\isasymO}{\isasymN}{\isasymT}{\isasymY}{\isasymP}{\isasymE}\ {\isacharcolon}{\kern0pt}{\isacharcolon}{\kern0pt}\ {\isachardoublequoteopen}{\isacharparenleft}{\kern0pt}{\isacharparenleft}{\kern0pt}{\isacharprime}{\kern0pt}{\isasymalpha}\ {\isasymRightarrow}\ {\isacharprime}{\kern0pt}{\isasymbeta}\ {\isasymRightarrow}\isanewline}%
\SNIP{definition:selectBrakeComponent------------------1}{%
\ \ \ \ \ \ \ \ \ \ \ \ \ \ \ \ \ \ \ \ \ \ \ \ \ \ \ \ \ \ \ \ \ \ \ \ \ \ \ \ \ \ \ \ \ \ \ \ \ \ \ \ \ \ \ \ \ \ \ \ {\isasymlangle}{\isasymlangle}{\isacharprime}{\kern0pt}{\isasymalpha}{\isasymrangle}\isactrlsub {\isasymbottom}{\isasymrangle}\isactrlsub {\isasymbottom}{\isacharparenright}{\kern0pt}\ {\isasymRightarrow}\isanewline}%
\SNIP{definition:selectBrakeComponent------------------2}{%
\ \ \ \ \ \ \ \ \ \ \ \ \ \ \ \ \ \ \ \ \ \ \ \ \ \ \ \ \ \ \ \ \ \ \ \ \ \ \ \ \ \ \ \ \ \ \ \ \ \ \ \ \ \ \ \ \ \ string\ {\isasymRightarrow}\ {\isacharprime}{\kern0pt}a{\isacharcolon}{\kern0pt}{\isacharcolon}{\kern0pt}null{\isacharparenright}{\kern0pt}\ {\isasymRightarrow}\isanewline}%
\SNIP{definition:selectBrakeComponent------------------3}{%
\ \ \ \ \ \ \ \ \ \ \ \ \ \ \ \ \ \ \ \ \ \ \ \ \ \ \ \ \ \ \ \ \ \ \ \ \ \ \ \ \ \ \ \ \ \ \ \ \ \ \ \ \ \ \ \ {\isasymT}\isactrlsub B\isactrlsub r\isactrlsub a\isactrlsub k\isactrlsub e\isactrlsub C\isactrlsub o\isactrlsub m\isactrlsub p\isactrlsub o\isactrlsub n\isactrlsub e\isactrlsub n\isactrlsub t\ {\isasymRightarrow}\ {\isacharprime}{\kern0pt}a{\isachardoublequoteclose}\ \isakeywordTWO{where}\isanewline}%
\SNIP{definition:selectBrakeComponent------------------4}{%
\ \ {\isachardoublequoteopen}select\isactrlsub B\isactrlsub r\isactrlsub a\isactrlsub k\isactrlsub e\isactrlsub C\isactrlsub o\isactrlsub m\isactrlsub p\isactrlsub o\isactrlsub n\isactrlsub e\isactrlsub n\isactrlsub t{\isasymS}{\isasymP}{\isasymE}{\isasymC}{\isasymI}{\isasymF}{\isasymI}{\isasymC}{\isasymA}{\isasymT}{\isasymI}{\isasymO}{\isasymN}{\isasymT}{\isasymY}{\isasymP}{\isasymE}\ f\ {\isasymequiv}\ {\isacharparenleft}{\kern0pt}{\isasymlambda}\ X{\isacharcolon}{\kern0pt}{\isacharcolon}{\kern0pt}{\isasymT}\isactrlsub B\isactrlsub r\isactrlsub a\isactrlsub k\isactrlsub e\isactrlsub C\isactrlsub o\isactrlsub m\isactrlsub p\isactrlsub o\isactrlsub n\isactrlsub e\isactrlsub n\isactrlsub t{\isachardot}{\kern0pt}\isanewline}%
\SNIP{definition:selectBrakeComponent------------------5}{%
\ \ \ \ \ \ case\ X\ of\isanewline}%
\SNIP{definition:selectBrakeComponent------------------6}{%
\ \ \ \ \ \ \ \ {\isacharparenleft}{\kern0pt}mk\isactrlsub B\isactrlsub r\isactrlsub a\isactrlsub k\isactrlsub e\isactrlsub C\isactrlsub o\isactrlsub m\isactrlsub p\isactrlsub o\isactrlsub n\isactrlsub e\isactrlsub n\isactrlsub t\ {\isacharparenleft}{\kern0pt}{\isacharunderscore}{\kern0pt}{\isacharcolon}{\kern0pt}{\isacharcolon}{\kern0pt}oid{\isacharparenright}{\kern0pt}\ {\isasymbottom}\ {\isacharunderscore}{\kern0pt}\ {\isacharunderscore}{\kern0pt}\ {\isacharunderscore}{\kern0pt}{\isacharparenright}{\kern0pt}\ \ \ {\isasymRightarrow}\ null\ {\isacharbar}{\kern0pt}\isanewline}%
\SNIP{definition:selectBrakeComponent------------------7}{%
\ \ \ \ \ \ \ \ {\isacharparenleft}{\kern0pt}mk\isactrlsub B\isactrlsub r\isactrlsub a\isactrlsub k\isactrlsub e\isactrlsub C\isactrlsub o\isactrlsub m\isactrlsub p\isactrlsub o\isactrlsub n\isactrlsub e\isactrlsub n\isactrlsub t\ {\isacharparenleft}{\kern0pt}{\isacharunderscore}{\kern0pt}{\isacharcolon}{\kern0pt}{\isacharcolon}{\kern0pt}oid{\isacharparenright}{\kern0pt}\ {\isasymlfloor}mb{\isacharcolon}{\kern0pt}{\isacharcolon}{\kern0pt}string{\isasymrfloor}\ {\isacharunderscore}{\kern0pt}\ {\isacharunderscore}{\kern0pt}\ {\isacharunderscore}{\kern0pt}{\isacharparenright}{\kern0pt}\ {\isasymRightarrow}\isanewline}%
\SNIP{definition:selectBrakeComponent------------------8}{%
\ \ \ \ \ \ \ \ \ \ f\ {\isacharparenleft}{\kern0pt}{\isasymlambda}\ {\isacharparenleft}{\kern0pt}x{\isacharcolon}{\kern0pt}{\isacharcolon}{\kern0pt}{\isacharprime}{\kern0pt}{\isasymalpha}{\isacharparenright}{\kern0pt}\ {\isacharparenleft}{\kern0pt}{\isacharunderscore}{\kern0pt}{\isacharcolon}{\kern0pt}{\isacharcolon}{\kern0pt}{\isacharprime}{\kern0pt}{\isasymbeta}{\isacharparenright}{\kern0pt}{\isachardot}{\kern0pt}\ {\isasymlfloor}{\isasymlfloor}x{\isasymrfloor}{\isasymrfloor}{\isacharparenright}{\kern0pt}\ mb{\isacharparenright}{\kern0pt}{\isachardoublequoteclose}}%
\SNIP{definition:selectBrakeComponent-----------0}{%
\setisabellecontext{Brake{\isacharunderscore}{\kern0pt}System}%
\isakeywordONE{definition}\isamarkupfalse%
\ select\isactrlsub B\isactrlsub r\isactrlsub a\isactrlsub k\isactrlsub e\isactrlsub C\isactrlsub o\isactrlsub m\isactrlsub p\isactrlsub o\isactrlsub n\isactrlsub e\isactrlsub n\isactrlsub t{\isasymO}{\isasymE}{\isasymM}{\isacharunderscore}{\kern0pt}{\isasymN}{\isasymU}{\isasymM}{\isasymB}{\isasymE}{\isasymR}\ {\isacharcolon}{\kern0pt}{\isacharcolon}{\kern0pt}\ {\isachardoublequoteopen}{\isacharparenleft}{\kern0pt}{\isacharparenleft}{\kern0pt}{\isacharprime}{\kern0pt}{\isasymalpha}\ {\isasymRightarrow}\ {\isacharprime}{\kern0pt}{\isasymbeta}\ {\isasymRightarrow}\ {\isasymlangle}{\isasymlangle}{\isacharprime}{\kern0pt}{\isasymalpha}{\isasymrangle}\isactrlsub {\isasymbottom}{\isasymrangle}\isactrlsub {\isasymbottom}{\isacharparenright}{\kern0pt}\ {\isasymRightarrow}\isanewline}%
\SNIP{definition:selectBrakeComponent-----------1}{%
\ \ \ \ \ \ \ \ \ \ \ \ \ \ \ \ \ \ \ \ \ \ \ \ \ \ \ \ \ \ \ \ \ \ \ \ \ \ \ \ \ \ \ \ \ \ \ \ \ \ \ \ int\ {\isasymRightarrow}\ {\isacharprime}{\kern0pt}a{\isacharcolon}{\kern0pt}{\isacharcolon}{\kern0pt}null{\isacharparenright}{\kern0pt}\ {\isasymRightarrow}\isanewline}%
\SNIP{definition:selectBrakeComponent-----------2}{%
\ \ \ \ \ \ \ \ \ \ \ \ \ \ \ \ \ \ \ \ \ \ \ \ \ \ \ \ \ \ \ \ \ \ \ \ \ \ \ \ \ \ \ \ \ \ \ \ \ \ {\isasymT}\isactrlsub B\isactrlsub r\isactrlsub a\isactrlsub k\isactrlsub e\isactrlsub C\isactrlsub o\isactrlsub m\isactrlsub p\isactrlsub o\isactrlsub n\isactrlsub e\isactrlsub n\isactrlsub t\ {\isasymRightarrow}\ {\isacharprime}{\kern0pt}a{\isachardoublequoteclose}\ \isakeywordTWO{where}\isanewline}%
\SNIP{definition:selectBrakeComponent-----------3}{%
\ \ {\isachardoublequoteopen}select\isactrlsub B\isactrlsub r\isactrlsub a\isactrlsub k\isactrlsub e\isactrlsub C\isactrlsub o\isactrlsub m\isactrlsub p\isactrlsub o\isactrlsub n\isactrlsub e\isactrlsub n\isactrlsub t{\isasymO}{\isasymE}{\isasymM}{\isacharunderscore}{\kern0pt}{\isasymN}{\isasymU}{\isasymM}{\isasymB}{\isasymE}{\isasymR}\ f\ {\isasymequiv}\ {\isacharparenleft}{\kern0pt}{\isasymlambda}\ X{\isacharcolon}{\kern0pt}{\isacharcolon}{\kern0pt}{\isasymT}\isactrlsub B\isactrlsub r\isactrlsub a\isactrlsub k\isactrlsub e\isactrlsub C\isactrlsub o\isactrlsub m\isactrlsub p\isactrlsub o\isactrlsub n\isactrlsub e\isactrlsub n\isactrlsub t{\isachardot}{\kern0pt}\isanewline}%
\SNIP{definition:selectBrakeComponent-----------4}{%
\ \ \ \ \ \ case\ X\ of\isanewline}%
\SNIP{definition:selectBrakeComponent-----------5}{%
\ \ \ \ \ \ \ \ {\isacharparenleft}{\kern0pt}mk\isactrlsub B\isactrlsub r\isactrlsub a\isactrlsub k\isactrlsub e\isactrlsub C\isactrlsub o\isactrlsub m\isactrlsub p\isactrlsub o\isactrlsub n\isactrlsub e\isactrlsub n\isactrlsub t\ {\isacharparenleft}{\kern0pt}{\isacharunderscore}{\kern0pt}{\isacharcolon}{\kern0pt}{\isacharcolon}{\kern0pt}oid{\isacharparenright}{\kern0pt}\ {\isacharunderscore}{\kern0pt}\ {\isasymbottom}\ {\isacharunderscore}{\kern0pt}\ {\isacharunderscore}{\kern0pt}{\isacharparenright}{\kern0pt}\ \ \ {\isasymRightarrow}\ null\ {\isacharbar}{\kern0pt}\isanewline}%
\SNIP{definition:selectBrakeComponent-----------6}{%
\ \ \ \ \ \ \ \ {\isacharparenleft}{\kern0pt}mk\isactrlsub B\isactrlsub r\isactrlsub a\isactrlsub k\isactrlsub e\isactrlsub C\isactrlsub o\isactrlsub m\isactrlsub p\isactrlsub o\isactrlsub n\isactrlsub e\isactrlsub n\isactrlsub t\ {\isacharparenleft}{\kern0pt}{\isacharunderscore}{\kern0pt}{\isacharcolon}{\kern0pt}{\isacharcolon}{\kern0pt}oid{\isacharparenright}{\kern0pt}\ {\isacharunderscore}{\kern0pt}\ {\isasymlfloor}mb{\isacharcolon}{\kern0pt}{\isacharcolon}{\kern0pt}int{\isasymrfloor}\ {\isacharunderscore}{\kern0pt}\ {\isacharunderscore}{\kern0pt}{\isacharparenright}{\kern0pt}\ {\isasymRightarrow}\isanewline}%
\SNIP{definition:selectBrakeComponent-----------7}{%
\ \ \ \ \ \ \ \ \ \ f\ {\isacharparenleft}{\kern0pt}{\isasymlambda}\ {\isacharparenleft}{\kern0pt}x{\isacharcolon}{\kern0pt}{\isacharcolon}{\kern0pt}{\isacharprime}{\kern0pt}{\isasymalpha}{\isacharparenright}{\kern0pt}\ {\isacharparenleft}{\kern0pt}{\isacharunderscore}{\kern0pt}{\isacharcolon}{\kern0pt}{\isacharcolon}{\kern0pt}{\isacharprime}{\kern0pt}{\isasymbeta}{\isacharparenright}{\kern0pt}{\isachardot}{\kern0pt}\ {\isasymlfloor}{\isasymlfloor}x{\isasymrfloor}{\isasymrfloor}{\isacharparenright}{\kern0pt}\ mb{\isacharparenright}{\kern0pt}{\isachardoublequoteclose}}%
\SNIP{definition:selectBrakeComponent----------------0}{%
\setisabellecontext{Brake{\isacharunderscore}{\kern0pt}System}%
\isakeywordONE{definition}\isamarkupfalse%
\ select\isactrlsub B\isactrlsub r\isactrlsub a\isactrlsub k\isactrlsub e\isactrlsub C\isactrlsub o\isactrlsub m\isactrlsub p\isactrlsub o\isactrlsub n\isactrlsub e\isactrlsub n\isactrlsub t{\isasymF}{\isasymI}{\isasymT}{\isasymT}{\isasymI}{\isasymN}{\isasymG}{\isasymP}{\isasymO}{\isasymS}{\isasymI}{\isasymT}{\isasymI}{\isasymO}{\isasymN}\ {\isacharcolon}{\kern0pt}{\isacharcolon}{\kern0pt}\ {\isachardoublequoteopen}{\isacharparenleft}{\kern0pt}{\isacharparenleft}{\kern0pt}{\isacharprime}{\kern0pt}{\isasymalpha}\ {\isasymRightarrow}\ {\isacharprime}{\kern0pt}{\isasymbeta}\ {\isasymRightarrow}\isanewline}%
\SNIP{definition:selectBrakeComponent----------------1}{%
\ \ \ \ \ \ \ \ \ \ \ \ \ \ \ \ \ \ \ \ \ \ \ \ \ \ \ \ \ \ \ \ \ \ \ \ \ \ \ \ \ \ \ \ \ \ \ \ \ \ \ \ \ \ \ \ \ \ {\isasymlangle}{\isasymlangle}{\isacharprime}{\kern0pt}{\isasymalpha}{\isasymrangle}\isactrlsub {\isasymbottom}{\isasymrangle}\isactrlsub {\isasymbottom}{\isacharparenright}{\kern0pt}\ {\isasymRightarrow}\isanewline}%
\SNIP{definition:selectBrakeComponent----------------2}{%
\ \ \ \ \ \ \ \ \ \ \ \ \ \ \ \ \ \ \ \ \ \ \ \ \ \ \ \ \ \ \ \ \ \ \ \ \ \ \ \ \ \ \ \ \ \ \ \ \ \ \ \ \ \ \ \ string\ {\isasymRightarrow}\ {\isacharprime}{\kern0pt}a{\isacharcolon}{\kern0pt}{\isacharcolon}{\kern0pt}null{\isacharparenright}{\kern0pt}\ {\isasymRightarrow}\isanewline}%
\SNIP{definition:selectBrakeComponent----------------3}{%
\ \ \ \ \ \ \ \ \ \ \ \ \ \ \ \ \ \ \ \ \ \ \ \ \ \ \ \ \ \ \ \ \ \ \ \ \ \ \ \ \ \ \ \ \ \ \ \ \ \ \ \ \ \ {\isasymT}\isactrlsub B\isactrlsub r\isactrlsub a\isactrlsub k\isactrlsub e\isactrlsub C\isactrlsub o\isactrlsub m\isactrlsub p\isactrlsub o\isactrlsub n\isactrlsub e\isactrlsub n\isactrlsub t\ {\isasymRightarrow}\ {\isacharprime}{\kern0pt}a{\isachardoublequoteclose}\ \isakeywordTWO{where}\isanewline}%
\SNIP{definition:selectBrakeComponent----------------4}{%
\ \ {\isachardoublequoteopen}select\isactrlsub B\isactrlsub r\isactrlsub a\isactrlsub k\isactrlsub e\isactrlsub C\isactrlsub o\isactrlsub m\isactrlsub p\isactrlsub o\isactrlsub n\isactrlsub e\isactrlsub n\isactrlsub t{\isasymF}{\isasymI}{\isasymT}{\isasymT}{\isasymI}{\isasymN}{\isasymG}{\isasymP}{\isasymO}{\isasymS}{\isasymI}{\isasymT}{\isasymI}{\isasymO}{\isasymN}\ f\ {\isasymequiv}\ {\isacharparenleft}{\kern0pt}{\isasymlambda}\ X{\isacharcolon}{\kern0pt}{\isacharcolon}{\kern0pt}{\isasymT}\isactrlsub B\isactrlsub r\isactrlsub a\isactrlsub k\isactrlsub e\isactrlsub C\isactrlsub o\isactrlsub m\isactrlsub p\isactrlsub o\isactrlsub n\isactrlsub e\isactrlsub n\isactrlsub t{\isachardot}{\kern0pt}\isanewline}%
\SNIP{definition:selectBrakeComponent----------------5}{%
\ \ \ \ \ \ case\ X\ of\isanewline}%
\SNIP{definition:selectBrakeComponent----------------6}{%
\ \ \ \ \ \ \ \ {\isacharparenleft}{\kern0pt}mk\isactrlsub B\isactrlsub r\isactrlsub a\isactrlsub k\isactrlsub e\isactrlsub C\isactrlsub o\isactrlsub m\isactrlsub p\isactrlsub o\isactrlsub n\isactrlsub e\isactrlsub n\isactrlsub t\ {\isacharparenleft}{\kern0pt}{\isacharunderscore}{\kern0pt}{\isacharcolon}{\kern0pt}{\isacharcolon}{\kern0pt}oid{\isacharparenright}{\kern0pt}\ {\isacharunderscore}{\kern0pt}\ {\isacharunderscore}{\kern0pt}\ {\isasymbottom}\ {\isacharunderscore}{\kern0pt}{\isacharparenright}{\kern0pt}\ \ \ {\isasymRightarrow}\ null\ {\isacharbar}{\kern0pt}\isanewline}%
\SNIP{definition:selectBrakeComponent----------------7}{%
\ \ \ \ \ \ \ \ {\isacharparenleft}{\kern0pt}mk\isactrlsub B\isactrlsub r\isactrlsub a\isactrlsub k\isactrlsub e\isactrlsub C\isactrlsub o\isactrlsub m\isactrlsub p\isactrlsub o\isactrlsub n\isactrlsub e\isactrlsub n\isactrlsub t\ {\isacharparenleft}{\kern0pt}{\isacharunderscore}{\kern0pt}{\isacharcolon}{\kern0pt}{\isacharcolon}{\kern0pt}oid{\isacharparenright}{\kern0pt}\ {\isacharunderscore}{\kern0pt}\ {\isacharunderscore}{\kern0pt}\ {\isasymlfloor}mb{\isacharcolon}{\kern0pt}{\isacharcolon}{\kern0pt}string{\isasymrfloor}\ {\isacharunderscore}{\kern0pt}{\isacharparenright}{\kern0pt}\ {\isasymRightarrow}\isanewline}%
\SNIP{definition:selectBrakeComponent----------------8}{%
\ \ \ \ \ \ \ \ \ \ f\ {\isacharparenleft}{\kern0pt}{\isasymlambda}\ {\isacharparenleft}{\kern0pt}x{\isacharcolon}{\kern0pt}{\isacharcolon}{\kern0pt}{\isacharprime}{\kern0pt}{\isasymalpha}{\isacharparenright}{\kern0pt}\ {\isacharparenleft}{\kern0pt}{\isacharunderscore}{\kern0pt}{\isacharcolon}{\kern0pt}{\isacharcolon}{\kern0pt}{\isacharprime}{\kern0pt}{\isasymbeta}{\isacharparenright}{\kern0pt}{\isachardot}{\kern0pt}\ {\isasymlfloor}{\isasymlfloor}x{\isasymrfloor}{\isasymrfloor}{\isacharparenright}{\kern0pt}\ mb{\isacharparenright}{\kern0pt}{\isachardoublequoteclose}}%
\SNIP{definition:selectBrakeComponent---0}{%
\setisabellecontext{Brake{\isacharunderscore}{\kern0pt}System}%
\isakeywordONE{definition}\isamarkupfalse%
\ select\isactrlsub B\isactrlsub r\isactrlsub a\isactrlsub k\isactrlsub e\isactrlsub C\isactrlsub o\isactrlsub m\isactrlsub p\isactrlsub o\isactrlsub n\isactrlsub e\isactrlsub n\isactrlsub t{\isasymI}{\isasymD}\ {\isacharcolon}{\kern0pt}{\isacharcolon}{\kern0pt}\ {\isachardoublequoteopen}{\isacharparenleft}{\kern0pt}{\isacharparenleft}{\kern0pt}{\isacharprime}{\kern0pt}{\isasymalpha}\ {\isasymRightarrow}\ {\isacharprime}{\kern0pt}{\isasymbeta}\ {\isasymRightarrow}\ {\isasymlangle}{\isasymlangle}{\isacharprime}{\kern0pt}{\isasymalpha}{\isasymrangle}\isactrlsub {\isasymbottom}{\isasymrangle}\isactrlsub {\isasymbottom}{\isacharparenright}{\kern0pt}\ {\isasymRightarrow}\isanewline}%
\SNIP{definition:selectBrakeComponent---1}{%
\ \ \ \ \ \ \ \ \ \ \ \ \ \ \ \ \ \ \ \ \ \ \ \ \ \ \ \ \ \ \ \ \ \ \ \ \ \ \ \ string\ {\isasymRightarrow}\ {\isacharprime}{\kern0pt}a{\isacharcolon}{\kern0pt}{\isacharcolon}{\kern0pt}null{\isacharparenright}{\kern0pt}\ {\isasymRightarrow}\isanewline}%
\SNIP{definition:selectBrakeComponent---2}{%
\ \ \ \ \ \ \ \ \ \ \ \ \ \ \ \ \ \ \ \ \ \ \ \ \ \ \ \ \ \ \ \ \ \ \ \ \ \ {\isasymT}\isactrlsub B\isactrlsub r\isactrlsub a\isactrlsub k\isactrlsub e\isactrlsub C\isactrlsub o\isactrlsub m\isactrlsub p\isactrlsub o\isactrlsub n\isactrlsub e\isactrlsub n\isactrlsub t\ {\isasymRightarrow}\ {\isacharprime}{\kern0pt}a{\isachardoublequoteclose}\ \isakeywordTWO{where}\isanewline}%
\SNIP{definition:selectBrakeComponent---3}{%
\ \ {\isachardoublequoteopen}select\isactrlsub B\isactrlsub r\isactrlsub a\isactrlsub k\isactrlsub e\isactrlsub C\isactrlsub o\isactrlsub m\isactrlsub p\isactrlsub o\isactrlsub n\isactrlsub e\isactrlsub n\isactrlsub t{\isasymI}{\isasymD}\ f\ {\isasymequiv}\ {\isacharparenleft}{\kern0pt}{\isasymlambda}\ X{\isacharcolon}{\kern0pt}{\isacharcolon}{\kern0pt}{\isasymT}\isactrlsub B\isactrlsub r\isactrlsub a\isactrlsub k\isactrlsub e\isactrlsub C\isactrlsub o\isactrlsub m\isactrlsub p\isactrlsub o\isactrlsub n\isactrlsub e\isactrlsub n\isactrlsub t{\isachardot}{\kern0pt}\isanewline}%
\SNIP{definition:selectBrakeComponent---4}{%
\ \ \ \ \ \ case\ X\ of\isanewline}%
\SNIP{definition:selectBrakeComponent---5}{%
\ \ \ \ \ \ \ \ {\isacharparenleft}{\kern0pt}mk\isactrlsub B\isactrlsub r\isactrlsub a\isactrlsub k\isactrlsub e\isactrlsub C\isactrlsub o\isactrlsub m\isactrlsub p\isactrlsub o\isactrlsub n\isactrlsub e\isactrlsub n\isactrlsub t\ {\isacharparenleft}{\kern0pt}{\isacharunderscore}{\kern0pt}{\isacharcolon}{\kern0pt}{\isacharcolon}{\kern0pt}oid{\isacharparenright}{\kern0pt}\ {\isacharunderscore}{\kern0pt}\ {\isacharunderscore}{\kern0pt}\ {\isasymbottom}\ {\isacharunderscore}{\kern0pt}{\isacharparenright}{\kern0pt}\ \ \ {\isasymRightarrow}\ null\ {\isacharbar}{\kern0pt}\isanewline}%
\SNIP{definition:selectBrakeComponent---6}{%
\ \ \ \ \ \ \ \ {\isacharparenleft}{\kern0pt}mk\isactrlsub B\isactrlsub r\isactrlsub a\isactrlsub k\isactrlsub e\isactrlsub C\isactrlsub o\isactrlsub m\isactrlsub p\isactrlsub o\isactrlsub n\isactrlsub e\isactrlsub n\isactrlsub t\ {\isacharparenleft}{\kern0pt}{\isacharunderscore}{\kern0pt}{\isacharcolon}{\kern0pt}{\isacharcolon}{\kern0pt}oid{\isacharparenright}{\kern0pt}\ {\isacharunderscore}{\kern0pt}\ {\isacharunderscore}{\kern0pt}\ {\isasymlfloor}mb{\isacharcolon}{\kern0pt}{\isacharcolon}{\kern0pt}string{\isasymrfloor}\ {\isacharunderscore}{\kern0pt}{\isacharparenright}{\kern0pt}\ {\isasymRightarrow}\isanewline}%
\SNIP{definition:selectBrakeComponent---7}{%
\ \ \ \ \ \ \ \ \ \ f\ {\isacharparenleft}{\kern0pt}{\isasymlambda}\ {\isacharparenleft}{\kern0pt}x{\isacharcolon}{\kern0pt}{\isacharcolon}{\kern0pt}{\isacharprime}{\kern0pt}{\isasymalpha}{\isacharparenright}{\kern0pt}\ {\isacharparenleft}{\kern0pt}{\isacharunderscore}{\kern0pt}{\isacharcolon}{\kern0pt}{\isacharcolon}{\kern0pt}{\isacharprime}{\kern0pt}{\isasymbeta}{\isacharparenright}{\kern0pt}{\isachardot}{\kern0pt}\ {\isasymlfloor}{\isasymlfloor}x{\isasymrfloor}{\isasymrfloor}{\isacharparenright}{\kern0pt}\ mb{\isacharparenright}{\kern0pt}{\isachardoublequoteclose}}%
\SNIP{definition:selectABSSensor------------------0}{%
\setisabellecontext{Brake{\isacharunderscore}{\kern0pt}System}%
\isakeywordONE{definition}\isamarkupfalse%
\ select\isactrlsub A\isactrlsub B\isactrlsub S\isactrlsub S\isactrlsub e\isactrlsub n\isactrlsub s\isactrlsub o\isactrlsub r{\isasymS}{\isasymP}{\isasymE}{\isasymC}{\isasymI}{\isasymF}{\isasymI}{\isasymC}{\isasymA}{\isasymT}{\isasymI}{\isasymO}{\isasymN}{\isasymT}{\isasymY}{\isasymP}{\isasymE}\ {\isacharcolon}{\kern0pt}{\isacharcolon}{\kern0pt}\ {\isachardoublequoteopen}{\isacharparenleft}{\kern0pt}{\isacharparenleft}{\kern0pt}{\isacharprime}{\kern0pt}{\isasymalpha}\ {\isasymRightarrow}\ {\isacharprime}{\kern0pt}{\isasymbeta}\ {\isasymRightarrow}\isanewline}%
\SNIP{definition:selectABSSensor------------------1}{%
\ \ \ \ \ \ \ \ \ \ \ \ \ \ \ \ \ \ \ \ \ \ \ \ \ \ \ \ \ \ \ \ \ \ \ \ \ \ \ \ \ \ \ \ \ \ \ \ \ \ \ \ \ \ \ \ {\isasymlangle}{\isasymlangle}{\isacharprime}{\kern0pt}{\isasymalpha}{\isasymrangle}\isactrlsub {\isasymbottom}{\isasymrangle}\isactrlsub {\isasymbottom}{\isacharparenright}{\kern0pt}\ {\isasymRightarrow}\isanewline}%
\SNIP{definition:selectABSSensor------------------2}{%
\ \ \ \ \ \ \ \ \ \ \ \ \ \ \ \ \ \ \ \ \ \ \ \ \ \ \ \ \ \ \ \ \ \ \ \ \ \ \ \ \ \ \ \ \ \ \ \ \ \ \ \ \ \ string\ {\isasymRightarrow}\ {\isacharprime}{\kern0pt}a{\isacharcolon}{\kern0pt}{\isacharcolon}{\kern0pt}null{\isacharparenright}{\kern0pt}\ {\isasymRightarrow}\isanewline}%
\SNIP{definition:selectABSSensor------------------3}{%
\ \ \ \ \ \ \ \ \ \ \ \ \ \ \ \ \ \ \ \ \ \ \ \ \ \ \ \ \ \ \ \ \ \ \ \ \ \ \ \ \ \ \ \ \ \ \ \ \ \ \ \ {\isasymT}\isactrlsub A\isactrlsub B\isactrlsub S\isactrlsub S\isactrlsub e\isactrlsub n\isactrlsub s\isactrlsub o\isactrlsub r\ {\isasymRightarrow}\ {\isacharprime}{\kern0pt}a{\isachardoublequoteclose}\ \isakeywordTWO{where}\isanewline}%
\SNIP{definition:selectABSSensor------------------4}{%
\ \ {\isachardoublequoteopen}select\isactrlsub A\isactrlsub B\isactrlsub S\isactrlsub S\isactrlsub e\isactrlsub n\isactrlsub s\isactrlsub o\isactrlsub r{\isasymS}{\isasymP}{\isasymE}{\isasymC}{\isasymI}{\isasymF}{\isasymI}{\isasymC}{\isasymA}{\isasymT}{\isasymI}{\isasymO}{\isasymN}{\isasymT}{\isasymY}{\isasymP}{\isasymE}\ f\ {\isasymequiv}\ {\isacharparenleft}{\kern0pt}{\isasymlambda}\ X{\isacharcolon}{\kern0pt}{\isacharcolon}{\kern0pt}{\isasymT}\isactrlsub A\isactrlsub B\isactrlsub S\isactrlsub S\isactrlsub e\isactrlsub n\isactrlsub s\isactrlsub o\isactrlsub r{\isachardot}{\kern0pt}\isanewline}%
\SNIP{definition:selectABSSensor------------------5}{%
\ \ \ \ \ \ case\ X\ of\isanewline}%
\SNIP{definition:selectABSSensor------------------6}{%
\ \ \ \ \ \ \ \ {\isacharparenleft}{\kern0pt}mk\isactrlsub A\isactrlsub B\isactrlsub S\isactrlsub S\isactrlsub e\isactrlsub n\isactrlsub s\isactrlsub o\isactrlsub r\ {\isacharparenleft}{\kern0pt}{\isacharunderscore}{\kern0pt}{\isacharcolon}{\kern0pt}{\isacharcolon}{\kern0pt}oid{\isacharparenright}{\kern0pt}\ {\isasymbottom}\ {\isacharunderscore}{\kern0pt}\ {\isacharunderscore}{\kern0pt}\ {\isacharunderscore}{\kern0pt}\ {\isacharunderscore}{\kern0pt}\ {\isacharunderscore}{\kern0pt}\ {\isacharunderscore}{\kern0pt}\ {\isacharunderscore}{\kern0pt}{\isacharparenright}{\kern0pt}\ \ \ {\isasymRightarrow}\ null\ {\isacharbar}{\kern0pt}\isanewline}%
\SNIP{definition:selectABSSensor------------------7}{%
\ \ \ \ \ \ \ \ {\isacharparenleft}{\kern0pt}mk\isactrlsub A\isactrlsub B\isactrlsub S\isactrlsub S\isactrlsub e\isactrlsub n\isactrlsub s\isactrlsub o\isactrlsub r\ {\isacharparenleft}{\kern0pt}{\isacharunderscore}{\kern0pt}{\isacharcolon}{\kern0pt}{\isacharcolon}{\kern0pt}oid{\isacharparenright}{\kern0pt}\ {\isasymlfloor}mb{\isacharcolon}{\kern0pt}{\isacharcolon}{\kern0pt}string{\isasymrfloor}\ {\isacharunderscore}{\kern0pt}\ {\isacharunderscore}{\kern0pt}\ {\isacharunderscore}{\kern0pt}\ {\isacharunderscore}{\kern0pt}\ {\isacharunderscore}{\kern0pt}\ {\isacharunderscore}{\kern0pt}\ {\isacharunderscore}{\kern0pt}{\isacharparenright}{\kern0pt}\ {\isasymRightarrow}\isanewline}%
\SNIP{definition:selectABSSensor------------------8}{%
\ \ \ \ \ \ \ \ \ \ f\ {\isacharparenleft}{\kern0pt}{\isasymlambda}\ {\isacharparenleft}{\kern0pt}x{\isacharcolon}{\kern0pt}{\isacharcolon}{\kern0pt}{\isacharprime}{\kern0pt}{\isasymalpha}{\isacharparenright}{\kern0pt}\ {\isacharparenleft}{\kern0pt}{\isacharunderscore}{\kern0pt}{\isacharcolon}{\kern0pt}{\isacharcolon}{\kern0pt}{\isacharprime}{\kern0pt}{\isasymbeta}{\isacharparenright}{\kern0pt}{\isachardot}{\kern0pt}\ {\isasymlfloor}{\isasymlfloor}x{\isasymrfloor}{\isasymrfloor}{\isacharparenright}{\kern0pt}\ mb{\isacharparenright}{\kern0pt}{\isachardoublequoteclose}}%
\SNIP{definition:selectABSSensor-----------0}{%
\setisabellecontext{Brake{\isacharunderscore}{\kern0pt}System}%
\isakeywordONE{definition}\isamarkupfalse%
\ select\isactrlsub A\isactrlsub B\isactrlsub S\isactrlsub S\isactrlsub e\isactrlsub n\isactrlsub s\isactrlsub o\isactrlsub r{\isasymO}{\isasymE}{\isasymM}{\isacharunderscore}{\kern0pt}{\isasymN}{\isasymU}{\isasymM}{\isasymB}{\isasymE}{\isasymR}\ {\isacharcolon}{\kern0pt}{\isacharcolon}{\kern0pt}\ {\isachardoublequoteopen}{\isacharparenleft}{\kern0pt}{\isacharparenleft}{\kern0pt}{\isacharprime}{\kern0pt}{\isasymalpha}\ {\isasymRightarrow}\ {\isacharprime}{\kern0pt}{\isasymbeta}\ {\isasymRightarrow}\ {\isasymlangle}{\isasymlangle}{\isacharprime}{\kern0pt}{\isasymalpha}{\isasymrangle}\isactrlsub {\isasymbottom}{\isasymrangle}\isactrlsub {\isasymbottom}{\isacharparenright}{\kern0pt}\ {\isasymRightarrow}\isanewline}%
\SNIP{definition:selectABSSensor-----------1}{%
\ \ \ \ \ \ \ \ \ \ \ \ \ \ \ \ \ \ \ \ \ \ \ \ \ \ \ \ \ \ \ \ \ \ \ \ \ \ \ \ \ \ \ \ \ \ \ \ int\ {\isasymRightarrow}\ {\isacharprime}{\kern0pt}a{\isacharcolon}{\kern0pt}{\isacharcolon}{\kern0pt}null{\isacharparenright}{\kern0pt}\ {\isasymRightarrow}\isanewline}%
\SNIP{definition:selectABSSensor-----------2}{%
\ \ \ \ \ \ \ \ \ \ \ \ \ \ \ \ \ \ \ \ \ \ \ \ \ \ \ \ \ \ \ \ \ \ \ \ \ \ \ \ \ \ \ \ \ \ {\isasymT}\isactrlsub A\isactrlsub B\isactrlsub S\isactrlsub S\isactrlsub e\isactrlsub n\isactrlsub s\isactrlsub o\isactrlsub r\ {\isasymRightarrow}\ {\isacharprime}{\kern0pt}a{\isachardoublequoteclose}\ \isakeywordTWO{where}\isanewline}%
\SNIP{definition:selectABSSensor-----------3}{%
\ \ {\isachardoublequoteopen}select\isactrlsub A\isactrlsub B\isactrlsub S\isactrlsub S\isactrlsub e\isactrlsub n\isactrlsub s\isactrlsub o\isactrlsub r{\isasymO}{\isasymE}{\isasymM}{\isacharunderscore}{\kern0pt}{\isasymN}{\isasymU}{\isasymM}{\isasymB}{\isasymE}{\isasymR}\ f\ {\isasymequiv}\ {\isacharparenleft}{\kern0pt}{\isasymlambda}\ X{\isacharcolon}{\kern0pt}{\isacharcolon}{\kern0pt}{\isasymT}\isactrlsub A\isactrlsub B\isactrlsub S\isactrlsub S\isactrlsub e\isactrlsub n\isactrlsub s\isactrlsub o\isactrlsub r{\isachardot}{\kern0pt}\isanewline}%
\SNIP{definition:selectABSSensor-----------4}{%
\ \ \ \ \ \ case\ X\ of\isanewline}%
\SNIP{definition:selectABSSensor-----------5}{%
\ \ \ \ \ \ \ \ {\isacharparenleft}{\kern0pt}mk\isactrlsub A\isactrlsub B\isactrlsub S\isactrlsub S\isactrlsub e\isactrlsub n\isactrlsub s\isactrlsub o\isactrlsub r\ {\isacharparenleft}{\kern0pt}{\isacharunderscore}{\kern0pt}{\isacharcolon}{\kern0pt}{\isacharcolon}{\kern0pt}oid{\isacharparenright}{\kern0pt}\ {\isacharunderscore}{\kern0pt}\ {\isasymbottom}\ {\isacharunderscore}{\kern0pt}\ {\isacharunderscore}{\kern0pt}\ {\isacharunderscore}{\kern0pt}\ {\isacharunderscore}{\kern0pt}\ {\isacharunderscore}{\kern0pt}\ {\isacharunderscore}{\kern0pt}{\isacharparenright}{\kern0pt}\ \ \ {\isasymRightarrow}\ null\ {\isacharbar}{\kern0pt}\isanewline}%
\SNIP{definition:selectABSSensor-----------6}{%
\ \ \ \ \ \ \ \ {\isacharparenleft}{\kern0pt}mk\isactrlsub A\isactrlsub B\isactrlsub S\isactrlsub S\isactrlsub e\isactrlsub n\isactrlsub s\isactrlsub o\isactrlsub r\ {\isacharparenleft}{\kern0pt}{\isacharunderscore}{\kern0pt}{\isacharcolon}{\kern0pt}{\isacharcolon}{\kern0pt}oid{\isacharparenright}{\kern0pt}\ {\isacharunderscore}{\kern0pt}\ {\isasymlfloor}mb{\isacharcolon}{\kern0pt}{\isacharcolon}{\kern0pt}int{\isasymrfloor}\ {\isacharunderscore}{\kern0pt}\ {\isacharunderscore}{\kern0pt}\ {\isacharunderscore}{\kern0pt}\ {\isacharunderscore}{\kern0pt}\ {\isacharunderscore}{\kern0pt}\ {\isacharunderscore}{\kern0pt}{\isacharparenright}{\kern0pt}\ {\isasymRightarrow}\isanewline}%
\SNIP{definition:selectABSSensor-----------7}{%
\ \ \ \ \ \ \ \ \ \ f\ {\isacharparenleft}{\kern0pt}{\isasymlambda}\ {\isacharparenleft}{\kern0pt}x{\isacharcolon}{\kern0pt}{\isacharcolon}{\kern0pt}{\isacharprime}{\kern0pt}{\isasymalpha}{\isacharparenright}{\kern0pt}\ {\isacharparenleft}{\kern0pt}{\isacharunderscore}{\kern0pt}{\isacharcolon}{\kern0pt}{\isacharcolon}{\kern0pt}{\isacharprime}{\kern0pt}{\isasymbeta}{\isacharparenright}{\kern0pt}{\isachardot}{\kern0pt}\ {\isasymlfloor}{\isasymlfloor}x{\isasymrfloor}{\isasymrfloor}{\isacharparenright}{\kern0pt}\ mb{\isacharparenright}{\kern0pt}{\isachardoublequoteclose}}%
\SNIP{definition:selectABSSensor----------------0}{%
\setisabellecontext{Brake{\isacharunderscore}{\kern0pt}System}%
\isakeywordONE{definition}\isamarkupfalse%
\ select\isactrlsub A\isactrlsub B\isactrlsub S\isactrlsub S\isactrlsub e\isactrlsub n\isactrlsub s\isactrlsub o\isactrlsub r{\isasymF}{\isasymI}{\isasymT}{\isasymT}{\isasymI}{\isasymN}{\isasymG}{\isasymP}{\isasymO}{\isasymS}{\isasymI}{\isasymT}{\isasymI}{\isasymO}{\isasymN}\ {\isacharcolon}{\kern0pt}{\isacharcolon}{\kern0pt}\ {\isachardoublequoteopen}{\isacharparenleft}{\kern0pt}{\isacharparenleft}{\kern0pt}{\isacharprime}{\kern0pt}{\isasymalpha}\ {\isasymRightarrow}\ {\isacharprime}{\kern0pt}{\isasymbeta}\ {\isasymRightarrow}\ {\isasymlangle}{\isasymlangle}{\isacharprime}{\kern0pt}{\isasymalpha}{\isasymrangle}\isactrlsub {\isasymbottom}{\isasymrangle}\isactrlsub {\isasymbottom}{\isacharparenright}{\kern0pt}\ {\isasymRightarrow}\isanewline}%
\SNIP{definition:selectABSSensor----------------1}{%
\ \ \ \ \ \ \ \ \ \ \ \ \ \ \ \ \ \ \ \ \ \ \ \ \ \ \ \ \ \ \ \ \ \ \ \ \ \ \ \ \ \ \ \ \ \ \ \ \ \ \ \ string\ {\isasymRightarrow}\ {\isacharprime}{\kern0pt}a{\isacharcolon}{\kern0pt}{\isacharcolon}{\kern0pt}null{\isacharparenright}{\kern0pt}\ {\isasymRightarrow}\isanewline}%
\SNIP{definition:selectABSSensor----------------2}{%
\ \ \ \ \ \ \ \ \ \ \ \ \ \ \ \ \ \ \ \ \ \ \ \ \ \ \ \ \ \ \ \ \ \ \ \ \ \ \ \ \ \ \ \ \ \ \ \ \ \ {\isasymT}\isactrlsub A\isactrlsub B\isactrlsub S\isactrlsub S\isactrlsub e\isactrlsub n\isactrlsub s\isactrlsub o\isactrlsub r\ {\isasymRightarrow}\ {\isacharprime}{\kern0pt}a{\isachardoublequoteclose}\ \isakeywordTWO{where}\isanewline}%
\SNIP{definition:selectABSSensor----------------3}{%
\ \ {\isachardoublequoteopen}select\isactrlsub A\isactrlsub B\isactrlsub S\isactrlsub S\isactrlsub e\isactrlsub n\isactrlsub s\isactrlsub o\isactrlsub r{\isasymF}{\isasymI}{\isasymT}{\isasymT}{\isasymI}{\isasymN}{\isasymG}{\isasymP}{\isasymO}{\isasymS}{\isasymI}{\isasymT}{\isasymI}{\isasymO}{\isasymN}\ f\ {\isasymequiv}\ {\isacharparenleft}{\kern0pt}{\isasymlambda}\ X{\isacharcolon}{\kern0pt}{\isacharcolon}{\kern0pt}{\isasymT}\isactrlsub A\isactrlsub B\isactrlsub S\isactrlsub S\isactrlsub e\isactrlsub n\isactrlsub s\isactrlsub o\isactrlsub r{\isachardot}{\kern0pt}\isanewline}%
\SNIP{definition:selectABSSensor----------------4}{%
\ \ \ \ \ \ case\ X\ of\isanewline}%
\SNIP{definition:selectABSSensor----------------5}{%
\ \ \ \ \ \ \ \ {\isacharparenleft}{\kern0pt}mk\isactrlsub A\isactrlsub B\isactrlsub S\isactrlsub S\isactrlsub e\isactrlsub n\isactrlsub s\isactrlsub o\isactrlsub r\ {\isacharparenleft}{\kern0pt}{\isacharunderscore}{\kern0pt}{\isacharcolon}{\kern0pt}{\isacharcolon}{\kern0pt}oid{\isacharparenright}{\kern0pt}\ {\isacharunderscore}{\kern0pt}\ {\isacharunderscore}{\kern0pt}\ {\isasymbottom}\ {\isacharunderscore}{\kern0pt}\ {\isacharunderscore}{\kern0pt}\ {\isacharunderscore}{\kern0pt}\ {\isacharunderscore}{\kern0pt}\ {\isacharunderscore}{\kern0pt}{\isacharparenright}{\kern0pt}\ \ \ {\isasymRightarrow}\ null\ {\isacharbar}{\kern0pt}\isanewline}%
\SNIP{definition:selectABSSensor----------------6}{%
\ \ \ \ \ \ \ \ {\isacharparenleft}{\kern0pt}mk\isactrlsub A\isactrlsub B\isactrlsub S\isactrlsub S\isactrlsub e\isactrlsub n\isactrlsub s\isactrlsub o\isactrlsub r\ {\isacharparenleft}{\kern0pt}{\isacharunderscore}{\kern0pt}{\isacharcolon}{\kern0pt}{\isacharcolon}{\kern0pt}oid{\isacharparenright}{\kern0pt}\ {\isacharunderscore}{\kern0pt}\ {\isacharunderscore}{\kern0pt}\ {\isasymlfloor}mb{\isacharcolon}{\kern0pt}{\isacharcolon}{\kern0pt}string{\isasymrfloor}\ {\isacharunderscore}{\kern0pt}\ {\isacharunderscore}{\kern0pt}\ {\isacharunderscore}{\kern0pt}\ {\isacharunderscore}{\kern0pt}\ {\isacharunderscore}{\kern0pt}{\isacharparenright}{\kern0pt}\ {\isasymRightarrow}\isanewline}%
\SNIP{definition:selectABSSensor----------------7}{%
\ \ \ \ \ \ \ \ \ \ f\ {\isacharparenleft}{\kern0pt}{\isasymlambda}\ {\isacharparenleft}{\kern0pt}x{\isacharcolon}{\kern0pt}{\isacharcolon}{\kern0pt}{\isacharprime}{\kern0pt}{\isasymalpha}{\isacharparenright}{\kern0pt}\ {\isacharparenleft}{\kern0pt}{\isacharunderscore}{\kern0pt}{\isacharcolon}{\kern0pt}{\isacharcolon}{\kern0pt}{\isacharprime}{\kern0pt}{\isasymbeta}{\isacharparenright}{\kern0pt}{\isachardot}{\kern0pt}\ {\isasymlfloor}{\isasymlfloor}x{\isasymrfloor}{\isasymrfloor}{\isacharparenright}{\kern0pt}\ mb{\isacharparenright}{\kern0pt}{\isachardoublequoteclose}}%
\SNIP{definition:selectABSSensor---0}{%
\setisabellecontext{Brake{\isacharunderscore}{\kern0pt}System}%
\isakeywordONE{definition}\isamarkupfalse%
\ select\isactrlsub A\isactrlsub B\isactrlsub S\isactrlsub S\isactrlsub e\isactrlsub n\isactrlsub s\isactrlsub o\isactrlsub r{\isasymI}{\isasymD}\ {\isacharcolon}{\kern0pt}{\isacharcolon}{\kern0pt}\ {\isachardoublequoteopen}{\isacharparenleft}{\kern0pt}{\isacharparenleft}{\kern0pt}{\isacharprime}{\kern0pt}{\isasymalpha}\ {\isasymRightarrow}\ {\isacharprime}{\kern0pt}{\isasymbeta}\ {\isasymRightarrow}\ {\isasymlangle}{\isasymlangle}{\isacharprime}{\kern0pt}{\isasymalpha}{\isasymrangle}\isactrlsub {\isasymbottom}{\isasymrangle}\isactrlsub {\isasymbottom}{\isacharparenright}{\kern0pt}\ {\isasymRightarrow}\ string\ {\isasymRightarrow}\ {\isacharprime}{\kern0pt}a{\isacharcolon}{\kern0pt}{\isacharcolon}{\kern0pt}null{\isacharparenright}{\kern0pt}\ {\isasymRightarrow}\isanewline}%
\SNIP{definition:selectABSSensor---1}{%
\ \ \ \ \ \ \ \ \ \ \ \ \ \ \ \ \ \ \ \ \ \ \ \ \ \ \ \ \ \ \ \ \ \ {\isasymT}\isactrlsub A\isactrlsub B\isactrlsub S\isactrlsub S\isactrlsub e\isactrlsub n\isactrlsub s\isactrlsub o\isactrlsub r\ {\isasymRightarrow}\ {\isacharprime}{\kern0pt}a{\isachardoublequoteclose}\ \isakeywordTWO{where}\isanewline}%
\SNIP{definition:selectABSSensor---2}{%
\ \ {\isachardoublequoteopen}select\isactrlsub A\isactrlsub B\isactrlsub S\isactrlsub S\isactrlsub e\isactrlsub n\isactrlsub s\isactrlsub o\isactrlsub r{\isasymI}{\isasymD}\ f\ {\isasymequiv}\ {\isacharparenleft}{\kern0pt}{\isasymlambda}\ X{\isacharcolon}{\kern0pt}{\isacharcolon}{\kern0pt}{\isasymT}\isactrlsub A\isactrlsub B\isactrlsub S\isactrlsub S\isactrlsub e\isactrlsub n\isactrlsub s\isactrlsub o\isactrlsub r{\isachardot}{\kern0pt}\isanewline}%
\SNIP{definition:selectABSSensor---3}{%
\ \ \ \ \ \ case\ X\ of\isanewline}%
\SNIP{definition:selectABSSensor---4}{%
\ \ \ \ \ \ \ \ {\isacharparenleft}{\kern0pt}mk\isactrlsub A\isactrlsub B\isactrlsub S\isactrlsub S\isactrlsub e\isactrlsub n\isactrlsub s\isactrlsub o\isactrlsub r\ {\isacharparenleft}{\kern0pt}{\isacharunderscore}{\kern0pt}{\isacharcolon}{\kern0pt}{\isacharcolon}{\kern0pt}oid{\isacharparenright}{\kern0pt}\ {\isacharunderscore}{\kern0pt}\ {\isacharunderscore}{\kern0pt}\ {\isacharunderscore}{\kern0pt}\ {\isasymbottom}\ {\isacharunderscore}{\kern0pt}\ {\isacharunderscore}{\kern0pt}\ {\isacharunderscore}{\kern0pt}\ {\isacharunderscore}{\kern0pt}{\isacharparenright}{\kern0pt}\ \ \ {\isasymRightarrow}\ null\ {\isacharbar}{\kern0pt}\isanewline}%
\SNIP{definition:selectABSSensor---5}{%
\ \ \ \ \ \ \ \ {\isacharparenleft}{\kern0pt}mk\isactrlsub A\isactrlsub B\isactrlsub S\isactrlsub S\isactrlsub e\isactrlsub n\isactrlsub s\isactrlsub o\isactrlsub r\ {\isacharparenleft}{\kern0pt}{\isacharunderscore}{\kern0pt}{\isacharcolon}{\kern0pt}{\isacharcolon}{\kern0pt}oid{\isacharparenright}{\kern0pt}\ {\isacharunderscore}{\kern0pt}\ {\isacharunderscore}{\kern0pt}\ {\isacharunderscore}{\kern0pt}\ {\isasymlfloor}mb{\isacharcolon}{\kern0pt}{\isacharcolon}{\kern0pt}string{\isasymrfloor}\ {\isacharunderscore}{\kern0pt}\ {\isacharunderscore}{\kern0pt}\ {\isacharunderscore}{\kern0pt}\ {\isacharunderscore}{\kern0pt}{\isacharparenright}{\kern0pt}\ {\isasymRightarrow}\isanewline}%
\SNIP{definition:selectABSSensor---6}{%
\ \ \ \ \ \ \ \ \ \ f\ {\isacharparenleft}{\kern0pt}{\isasymlambda}\ {\isacharparenleft}{\kern0pt}x{\isacharcolon}{\kern0pt}{\isacharcolon}{\kern0pt}{\isacharprime}{\kern0pt}{\isasymalpha}{\isacharparenright}{\kern0pt}\ {\isacharparenleft}{\kern0pt}{\isacharunderscore}{\kern0pt}{\isacharcolon}{\kern0pt}{\isacharcolon}{\kern0pt}{\isacharprime}{\kern0pt}{\isasymbeta}{\isacharparenright}{\kern0pt}{\isachardot}{\kern0pt}\ {\isasymlfloor}{\isasymlfloor}x{\isasymrfloor}{\isasymrfloor}{\isacharparenright}{\kern0pt}\ mb{\isacharparenright}{\kern0pt}{\isachardoublequoteclose}}%
\SNIP{definition:selectABSSensor-----------0}{%
\setisabellecontext{Brake{\isacharunderscore}{\kern0pt}System}%
\isakeywordONE{definition}\isamarkupfalse%
\ select\isactrlsub A\isactrlsub B\isactrlsub S\isactrlsub S\isactrlsub e\isactrlsub n\isactrlsub s\isactrlsub o\isactrlsub r{\isasymS}{\isasymE}{\isasymN}{\isasymS}{\isasymO}{\isasymR}{\isasymT}{\isasymY}{\isasymP}{\isasymE}\ {\isacharcolon}{\kern0pt}{\isacharcolon}{\kern0pt}\ {\isachardoublequoteopen}{\isacharparenleft}{\kern0pt}{\isacharparenleft}{\kern0pt}{\isacharprime}{\kern0pt}{\isasymalpha}\ {\isasymRightarrow}\ {\isacharprime}{\kern0pt}{\isasymbeta}\ {\isasymRightarrow}\ {\isasymlangle}{\isasymlangle}{\isacharprime}{\kern0pt}{\isasymalpha}{\isasymrangle}\isactrlsub {\isasymbottom}{\isasymrangle}\isactrlsub {\isasymbottom}{\isacharparenright}{\kern0pt}\ {\isasymRightarrow}\isanewline}%
\SNIP{definition:selectABSSensor-----------1}{%
\ \ \ \ \ \ \ \ \ \ \ \ \ \ \ \ \ \ \ \ \ \ \ \ \ \ \ \ \ \ \ \ \ \ \ \ \ \ \ \ \ \ \ \ \ \ string\ {\isasymRightarrow}\ {\isacharprime}{\kern0pt}a{\isacharcolon}{\kern0pt}{\isacharcolon}{\kern0pt}null{\isacharparenright}{\kern0pt}\ {\isasymRightarrow}\isanewline}%
\SNIP{definition:selectABSSensor-----------2}{%
\ \ \ \ \ \ \ \ \ \ \ \ \ \ \ \ \ \ \ \ \ \ \ \ \ \ \ \ \ \ \ \ \ \ \ \ \ \ \ \ \ \ \ \ {\isasymT}\isactrlsub A\isactrlsub B\isactrlsub S\isactrlsub S\isactrlsub e\isactrlsub n\isactrlsub s\isactrlsub o\isactrlsub r\ {\isasymRightarrow}\ {\isacharprime}{\kern0pt}a{\isachardoublequoteclose}\ \isakeywordTWO{where}\isanewline}%
\SNIP{definition:selectABSSensor-----------3}{%
\ \ {\isachardoublequoteopen}select\isactrlsub A\isactrlsub B\isactrlsub S\isactrlsub S\isactrlsub e\isactrlsub n\isactrlsub s\isactrlsub o\isactrlsub r{\isasymS}{\isasymE}{\isasymN}{\isasymS}{\isasymO}{\isasymR}{\isasymT}{\isasymY}{\isasymP}{\isasymE}\ f\ {\isasymequiv}\ {\isacharparenleft}{\kern0pt}{\isasymlambda}\ X{\isacharcolon}{\kern0pt}{\isacharcolon}{\kern0pt}{\isasymT}\isactrlsub A\isactrlsub B\isactrlsub S\isactrlsub S\isactrlsub e\isactrlsub n\isactrlsub s\isactrlsub o\isactrlsub r{\isachardot}{\kern0pt}\isanewline}%
\SNIP{definition:selectABSSensor-----------4}{%
\ \ \ \ \ \ case\ X\ of\isanewline}%
\SNIP{definition:selectABSSensor-----------5}{%
\ \ \ \ \ \ \ \ {\isacharparenleft}{\kern0pt}mk\isactrlsub A\isactrlsub B\isactrlsub S\isactrlsub S\isactrlsub e\isactrlsub n\isactrlsub s\isactrlsub o\isactrlsub r\ {\isacharparenleft}{\kern0pt}{\isacharunderscore}{\kern0pt}{\isacharcolon}{\kern0pt}{\isacharcolon}{\kern0pt}oid{\isacharparenright}{\kern0pt}\ {\isacharunderscore}{\kern0pt}\ {\isacharunderscore}{\kern0pt}\ {\isacharunderscore}{\kern0pt}\ {\isacharunderscore}{\kern0pt}\ {\isasymbottom}\ {\isacharunderscore}{\kern0pt}\ {\isacharunderscore}{\kern0pt}\ {\isacharunderscore}{\kern0pt}{\isacharparenright}{\kern0pt}\ \ \ {\isasymRightarrow}\ null\ {\isacharbar}{\kern0pt}\isanewline}%
\SNIP{definition:selectABSSensor-----------6}{%
\ \ \ \ \ \ \ \ {\isacharparenleft}{\kern0pt}mk\isactrlsub A\isactrlsub B\isactrlsub S\isactrlsub S\isactrlsub e\isactrlsub n\isactrlsub s\isactrlsub o\isactrlsub r\ {\isacharparenleft}{\kern0pt}{\isacharunderscore}{\kern0pt}{\isacharcolon}{\kern0pt}{\isacharcolon}{\kern0pt}oid{\isacharparenright}{\kern0pt}\ {\isacharunderscore}{\kern0pt}\ {\isacharunderscore}{\kern0pt}\ {\isacharunderscore}{\kern0pt}\ {\isacharunderscore}{\kern0pt}\ {\isasymlfloor}mb{\isacharcolon}{\kern0pt}{\isacharcolon}{\kern0pt}string{\isasymrfloor}\ {\isacharunderscore}{\kern0pt}\ {\isacharunderscore}{\kern0pt}\ {\isacharunderscore}{\kern0pt}{\isacharparenright}{\kern0pt}\ {\isasymRightarrow}\isanewline}%
\SNIP{definition:selectABSSensor-----------7}{%
\ \ \ \ \ \ \ \ \ \ f\ {\isacharparenleft}{\kern0pt}{\isasymlambda}\ {\isacharparenleft}{\kern0pt}x{\isacharcolon}{\kern0pt}{\isacharcolon}{\kern0pt}{\isacharprime}{\kern0pt}{\isasymalpha}{\isacharparenright}{\kern0pt}\ {\isacharparenleft}{\kern0pt}{\isacharunderscore}{\kern0pt}{\isacharcolon}{\kern0pt}{\isacharcolon}{\kern0pt}{\isacharprime}{\kern0pt}{\isasymbeta}{\isacharparenright}{\kern0pt}{\isachardot}{\kern0pt}\ {\isasymlfloor}{\isasymlfloor}x{\isasymrfloor}{\isasymrfloor}{\isacharparenright}{\kern0pt}\ mb{\isacharparenright}{\kern0pt}{\isachardoublequoteclose}}%
\SNIP{definition:selectABSSensor-------------0}{%
\setisabellecontext{Brake{\isacharunderscore}{\kern0pt}System}%
\isakeywordONE{definition}\isamarkupfalse%
\ select\isactrlsub A\isactrlsub B\isactrlsub S\isactrlsub S\isactrlsub e\isactrlsub n\isactrlsub s\isactrlsub o\isactrlsub r{\isasymF}{\isasymI}{\isasymT}{\isasymT}{\isasymI}{\isasymN}{\isasymG}{\isasymD}{\isasymE}{\isasymP}{\isasymT}{\isasymH}\ {\isacharcolon}{\kern0pt}{\isacharcolon}{\kern0pt}\ {\isachardoublequoteopen}{\isacharparenleft}{\kern0pt}{\isacharparenleft}{\kern0pt}{\isacharprime}{\kern0pt}{\isasymalpha}\ {\isasymRightarrow}\ {\isacharprime}{\kern0pt}{\isasymbeta}\ {\isasymRightarrow}\ {\isasymlangle}{\isasymlangle}{\isacharprime}{\kern0pt}{\isasymalpha}{\isasymrangle}\isactrlsub {\isasymbottom}{\isasymrangle}\isactrlsub {\isasymbottom}{\isacharparenright}{\kern0pt}\ {\isasymRightarrow}\isanewline}%
\SNIP{definition:selectABSSensor-------------1}{%
\ \ \ \ \ \ \ \ \ \ \ \ \ \ \ \ \ \ \ \ \ \ \ \ \ \ \ \ \ \ \ \ \ \ \ \ \ \ \ \ \ \ \ \ \ \ \ \ int\ {\isasymRightarrow}\ {\isacharprime}{\kern0pt}a{\isacharcolon}{\kern0pt}{\isacharcolon}{\kern0pt}null{\isacharparenright}{\kern0pt}\ {\isasymRightarrow}\isanewline}%
\SNIP{definition:selectABSSensor-------------2}{%
\ \ \ \ \ \ \ \ \ \ \ \ \ \ \ \ \ \ \ \ \ \ \ \ \ \ \ \ \ \ \ \ \ \ \ \ \ \ \ \ \ \ \ \ \ \ {\isasymT}\isactrlsub A\isactrlsub B\isactrlsub S\isactrlsub S\isactrlsub e\isactrlsub n\isactrlsub s\isactrlsub o\isactrlsub r\ {\isasymRightarrow}\ {\isacharprime}{\kern0pt}a{\isachardoublequoteclose}\ \isakeywordTWO{where}\isanewline}%
\SNIP{definition:selectABSSensor-------------3}{%
\ \ {\isachardoublequoteopen}select\isactrlsub A\isactrlsub B\isactrlsub S\isactrlsub S\isactrlsub e\isactrlsub n\isactrlsub s\isactrlsub o\isactrlsub r{\isasymF}{\isasymI}{\isasymT}{\isasymT}{\isasymI}{\isasymN}{\isasymG}{\isasymD}{\isasymE}{\isasymP}{\isasymT}{\isasymH}\ f\ {\isasymequiv}\ {\isacharparenleft}{\kern0pt}{\isasymlambda}\ X{\isacharcolon}{\kern0pt}{\isacharcolon}{\kern0pt}{\isasymT}\isactrlsub A\isactrlsub B\isactrlsub S\isactrlsub S\isactrlsub e\isactrlsub n\isactrlsub s\isactrlsub o\isactrlsub r{\isachardot}{\kern0pt}\isanewline}%
\SNIP{definition:selectABSSensor-------------4}{%
\ \ \ \ \ \ case\ X\ of\isanewline}%
\SNIP{definition:selectABSSensor-------------5}{%
\ \ \ \ \ \ \ \ {\isacharparenleft}{\kern0pt}mk\isactrlsub A\isactrlsub B\isactrlsub S\isactrlsub S\isactrlsub e\isactrlsub n\isactrlsub s\isactrlsub o\isactrlsub r\ {\isacharparenleft}{\kern0pt}{\isacharunderscore}{\kern0pt}{\isacharcolon}{\kern0pt}{\isacharcolon}{\kern0pt}oid{\isacharparenright}{\kern0pt}\ {\isacharunderscore}{\kern0pt}\ {\isacharunderscore}{\kern0pt}\ {\isacharunderscore}{\kern0pt}\ {\isacharunderscore}{\kern0pt}\ {\isacharunderscore}{\kern0pt}\ {\isasymbottom}\ {\isacharunderscore}{\kern0pt}\ {\isacharunderscore}{\kern0pt}{\isacharparenright}{\kern0pt}\ \ \ {\isasymRightarrow}\ null\ {\isacharbar}{\kern0pt}\isanewline}%
\SNIP{definition:selectABSSensor-------------6}{%
\ \ \ \ \ \ \ \ {\isacharparenleft}{\kern0pt}mk\isactrlsub A\isactrlsub B\isactrlsub S\isactrlsub S\isactrlsub e\isactrlsub n\isactrlsub s\isactrlsub o\isactrlsub r\ {\isacharparenleft}{\kern0pt}{\isacharunderscore}{\kern0pt}{\isacharcolon}{\kern0pt}{\isacharcolon}{\kern0pt}oid{\isacharparenright}{\kern0pt}\ {\isacharunderscore}{\kern0pt}\ {\isacharunderscore}{\kern0pt}\ {\isacharunderscore}{\kern0pt}\ {\isacharunderscore}{\kern0pt}\ {\isacharunderscore}{\kern0pt}\ {\isasymlfloor}mb{\isacharcolon}{\kern0pt}{\isacharcolon}{\kern0pt}int{\isasymrfloor}\ {\isacharunderscore}{\kern0pt}\ {\isacharunderscore}{\kern0pt}{\isacharparenright}{\kern0pt}\ {\isasymRightarrow}\isanewline}%
\SNIP{definition:selectABSSensor-------------7}{%
\ \ \ \ \ \ \ \ \ \ f\ {\isacharparenleft}{\kern0pt}{\isasymlambda}\ {\isacharparenleft}{\kern0pt}x{\isacharcolon}{\kern0pt}{\isacharcolon}{\kern0pt}{\isacharprime}{\kern0pt}{\isasymalpha}{\isacharparenright}{\kern0pt}\ {\isacharparenleft}{\kern0pt}{\isacharunderscore}{\kern0pt}{\isacharcolon}{\kern0pt}{\isacharcolon}{\kern0pt}{\isacharprime}{\kern0pt}{\isasymbeta}{\isacharparenright}{\kern0pt}{\isachardot}{\kern0pt}\ {\isasymlfloor}{\isasymlfloor}x{\isasymrfloor}{\isasymrfloor}{\isacharparenright}{\kern0pt}\ mb{\isacharparenright}{\kern0pt}{\isachardoublequoteclose}}%
\SNIP{definition:selectABSSensor-------------0}{%
\setisabellecontext{Brake{\isacharunderscore}{\kern0pt}System}%
\isakeywordONE{definition}\isamarkupfalse%
\ select\isactrlsub A\isactrlsub B\isactrlsub S\isactrlsub S\isactrlsub e\isactrlsub n\isactrlsub s\isactrlsub o\isactrlsub r{\isasymN}{\isasymU}{\isasymM}{\isasymB}{\isasymE}{\isasymR}{\isasymO}{\isasymF}{\isasymP}{\isasymI}{\isasymN}{\isasymS}\ {\isacharcolon}{\kern0pt}{\isacharcolon}{\kern0pt}\ {\isachardoublequoteopen}{\isacharparenleft}{\kern0pt}{\isacharparenleft}{\kern0pt}{\isacharprime}{\kern0pt}{\isasymalpha}\ {\isasymRightarrow}\ {\isacharprime}{\kern0pt}{\isasymbeta}\ {\isasymRightarrow}\ {\isasymlangle}{\isasymlangle}{\isacharprime}{\kern0pt}{\isasymalpha}{\isasymrangle}\isactrlsub {\isasymbottom}{\isasymrangle}\isactrlsub {\isasymbottom}{\isacharparenright}{\kern0pt}\ {\isasymRightarrow}\isanewline}%
\SNIP{definition:selectABSSensor-------------1}{%
\ \ \ \ \ \ \ \ \ \ \ \ \ \ \ \ \ \ \ \ \ \ \ \ \ \ \ \ \ \ \ \ \ \ \ \ \ \ \ \ \ \ \ \ \ \ \ \ \ \ int\ {\isasymRightarrow}\ {\isacharprime}{\kern0pt}a{\isacharcolon}{\kern0pt}{\isacharcolon}{\kern0pt}null{\isacharparenright}{\kern0pt}\ {\isasymRightarrow}\isanewline}%
\SNIP{definition:selectABSSensor-------------2}{%
\ \ \ \ \ \ \ \ \ \ \ \ \ \ \ \ \ \ \ \ \ \ \ \ \ \ \ \ \ \ \ \ \ \ \ \ \ \ \ \ \ \ \ \ \ \ \ \ {\isasymT}\isactrlsub A\isactrlsub B\isactrlsub S\isactrlsub S\isactrlsub e\isactrlsub n\isactrlsub s\isactrlsub o\isactrlsub r\ {\isasymRightarrow}\ {\isacharprime}{\kern0pt}a{\isachardoublequoteclose}\ \isakeywordTWO{where}\isanewline}%
\SNIP{definition:selectABSSensor-------------3}{%
\ \ {\isachardoublequoteopen}select\isactrlsub A\isactrlsub B\isactrlsub S\isactrlsub S\isactrlsub e\isactrlsub n\isactrlsub s\isactrlsub o\isactrlsub r{\isasymN}{\isasymU}{\isasymM}{\isasymB}{\isasymE}{\isasymR}{\isasymO}{\isasymF}{\isasymP}{\isasymI}{\isasymN}{\isasymS}\ f\ {\isasymequiv}\ {\isacharparenleft}{\kern0pt}{\isasymlambda}\ X{\isacharcolon}{\kern0pt}{\isacharcolon}{\kern0pt}{\isasymT}\isactrlsub A\isactrlsub B\isactrlsub S\isactrlsub S\isactrlsub e\isactrlsub n\isactrlsub s\isactrlsub o\isactrlsub r{\isachardot}{\kern0pt}\isanewline}%
\SNIP{definition:selectABSSensor-------------4}{%
\ \ \ \ \ \ case\ X\ of\isanewline}%
\SNIP{definition:selectABSSensor-------------5}{%
\ \ \ \ \ \ \ \ {\isacharparenleft}{\kern0pt}mk\isactrlsub A\isactrlsub B\isactrlsub S\isactrlsub S\isactrlsub e\isactrlsub n\isactrlsub s\isactrlsub o\isactrlsub r\ {\isacharparenleft}{\kern0pt}{\isacharunderscore}{\kern0pt}{\isacharcolon}{\kern0pt}{\isacharcolon}{\kern0pt}oid{\isacharparenright}{\kern0pt}\ {\isacharunderscore}{\kern0pt}\ {\isacharunderscore}{\kern0pt}\ {\isacharunderscore}{\kern0pt}\ {\isacharunderscore}{\kern0pt}\ {\isacharunderscore}{\kern0pt}\ {\isacharunderscore}{\kern0pt}\ {\isasymbottom}\ {\isacharunderscore}{\kern0pt}{\isacharparenright}{\kern0pt}\ \ \ {\isasymRightarrow}\ null\ {\isacharbar}{\kern0pt}\isanewline}%
\SNIP{definition:selectABSSensor-------------6}{%
\ \ \ \ \ \ \ \ {\isacharparenleft}{\kern0pt}mk\isactrlsub A\isactrlsub B\isactrlsub S\isactrlsub S\isactrlsub e\isactrlsub n\isactrlsub s\isactrlsub o\isactrlsub r\ {\isacharparenleft}{\kern0pt}{\isacharunderscore}{\kern0pt}{\isacharcolon}{\kern0pt}{\isacharcolon}{\kern0pt}oid{\isacharparenright}{\kern0pt}\ {\isacharunderscore}{\kern0pt}\ {\isacharunderscore}{\kern0pt}\ {\isacharunderscore}{\kern0pt}\ {\isacharunderscore}{\kern0pt}\ {\isacharunderscore}{\kern0pt}\ {\isacharunderscore}{\kern0pt}\ {\isasymlfloor}mb{\isacharcolon}{\kern0pt}{\isacharcolon}{\kern0pt}int{\isasymrfloor}\ {\isacharunderscore}{\kern0pt}{\isacharparenright}{\kern0pt}\ {\isasymRightarrow}\isanewline}%
\SNIP{definition:selectABSSensor-------------7}{%
\ \ \ \ \ \ \ \ \ \ f\ {\isacharparenleft}{\kern0pt}{\isasymlambda}\ {\isacharparenleft}{\kern0pt}x{\isacharcolon}{\kern0pt}{\isacharcolon}{\kern0pt}{\isacharprime}{\kern0pt}{\isasymalpha}{\isacharparenright}{\kern0pt}\ {\isacharparenleft}{\kern0pt}{\isacharunderscore}{\kern0pt}{\isacharcolon}{\kern0pt}{\isacharcolon}{\kern0pt}{\isacharprime}{\kern0pt}{\isasymbeta}{\isacharparenright}{\kern0pt}{\isachardot}{\kern0pt}\ {\isasymlfloor}{\isasymlfloor}x{\isasymrfloor}{\isasymrfloor}{\isacharparenright}{\kern0pt}\ mb{\isacharparenright}{\kern0pt}{\isachardoublequoteclose}}%
\SNIP{definition:selectABSSensor-----------0}{%
\setisabellecontext{Brake{\isacharunderscore}{\kern0pt}System}%
\isakeywordONE{definition}\isamarkupfalse%
\ select\isactrlsub A\isactrlsub B\isactrlsub S\isactrlsub S\isactrlsub e\isactrlsub n\isactrlsub s\isactrlsub o\isactrlsub r{\isasymL}{\isasymE}{\isasymN}{\isasymG}{\isasymT}{\isasymH}{\isasymI}{\isasymN}{\isasymM}{\isasymM}\ {\isacharcolon}{\kern0pt}{\isacharcolon}{\kern0pt}\ {\isachardoublequoteopen}{\isacharparenleft}{\kern0pt}{\isacharparenleft}{\kern0pt}{\isacharprime}{\kern0pt}{\isasymalpha}\ {\isasymRightarrow}\ {\isacharprime}{\kern0pt}{\isasymbeta}\ {\isasymRightarrow}\ {\isasymlangle}{\isasymlangle}{\isacharprime}{\kern0pt}{\isasymalpha}{\isasymrangle}\isactrlsub {\isasymbottom}{\isasymrangle}\isactrlsub {\isasymbottom}{\isacharparenright}{\kern0pt}\ {\isasymRightarrow}\isanewline}%
\SNIP{definition:selectABSSensor-----------1}{%
\ \ \ \ \ \ \ \ \ \ \ \ \ \ \ \ \ \ \ \ \ \ \ \ \ \ \ \ \ \ \ \ \ \ \ \ \ \ \ \ \ \ \ \ \ \ \ \ int\ {\isasymRightarrow}\ {\isacharprime}{\kern0pt}a{\isacharcolon}{\kern0pt}{\isacharcolon}{\kern0pt}null{\isacharparenright}{\kern0pt}\ {\isasymRightarrow}\isanewline}%
\SNIP{definition:selectABSSensor-----------2}{%
\ \ \ \ \ \ \ \ \ \ \ \ \ \ \ \ \ \ \ \ \ \ \ \ \ \ \ \ \ \ \ \ \ \ \ \ \ \ \ \ \ \ \ \ \ \ {\isasymT}\isactrlsub A\isactrlsub B\isactrlsub S\isactrlsub S\isactrlsub e\isactrlsub n\isactrlsub s\isactrlsub o\isactrlsub r\ {\isasymRightarrow}\ {\isacharprime}{\kern0pt}a{\isachardoublequoteclose}\ \isakeywordTWO{where}\isanewline}%
\SNIP{definition:selectABSSensor-----------3}{%
\ \ {\isachardoublequoteopen}select\isactrlsub A\isactrlsub B\isactrlsub S\isactrlsub S\isactrlsub e\isactrlsub n\isactrlsub s\isactrlsub o\isactrlsub r{\isasymL}{\isasymE}{\isasymN}{\isasymG}{\isasymT}{\isasymH}{\isasymI}{\isasymN}{\isasymM}{\isasymM}\ f\ {\isasymequiv}\ {\isacharparenleft}{\kern0pt}{\isasymlambda}\ X{\isacharcolon}{\kern0pt}{\isacharcolon}{\kern0pt}{\isasymT}\isactrlsub A\isactrlsub B\isactrlsub S\isactrlsub S\isactrlsub e\isactrlsub n\isactrlsub s\isactrlsub o\isactrlsub r{\isachardot}{\kern0pt}\isanewline}%
\SNIP{definition:selectABSSensor-----------4}{%
\ \ \ \ \ \ case\ X\ of\isanewline}%
\SNIP{definition:selectABSSensor-----------5}{%
\ \ \ \ \ \ \ \ {\isacharparenleft}{\kern0pt}mk\isactrlsub A\isactrlsub B\isactrlsub S\isactrlsub S\isactrlsub e\isactrlsub n\isactrlsub s\isactrlsub o\isactrlsub r\ {\isacharparenleft}{\kern0pt}{\isacharunderscore}{\kern0pt}{\isacharcolon}{\kern0pt}{\isacharcolon}{\kern0pt}oid{\isacharparenright}{\kern0pt}\ {\isacharunderscore}{\kern0pt}\ {\isacharunderscore}{\kern0pt}\ {\isacharunderscore}{\kern0pt}\ {\isacharunderscore}{\kern0pt}\ {\isacharunderscore}{\kern0pt}\ {\isacharunderscore}{\kern0pt}\ {\isacharunderscore}{\kern0pt}\ {\isasymbottom}{\isacharparenright}{\kern0pt}\ \ \ {\isasymRightarrow}\ null\ {\isacharbar}{\kern0pt}\isanewline}%
\SNIP{definition:selectABSSensor-----------6}{%
\ \ \ \ \ \ \ \ {\isacharparenleft}{\kern0pt}mk\isactrlsub A\isactrlsub B\isactrlsub S\isactrlsub S\isactrlsub e\isactrlsub n\isactrlsub s\isactrlsub o\isactrlsub r\ {\isacharparenleft}{\kern0pt}{\isacharunderscore}{\kern0pt}{\isacharcolon}{\kern0pt}{\isacharcolon}{\kern0pt}oid{\isacharparenright}{\kern0pt}\ {\isacharunderscore}{\kern0pt}\ {\isacharunderscore}{\kern0pt}\ {\isacharunderscore}{\kern0pt}\ {\isacharunderscore}{\kern0pt}\ {\isacharunderscore}{\kern0pt}\ {\isacharunderscore}{\kern0pt}\ {\isacharunderscore}{\kern0pt}\ {\isasymlfloor}mb{\isacharcolon}{\kern0pt}{\isacharcolon}{\kern0pt}int{\isasymrfloor}{\isacharparenright}{\kern0pt}\ {\isasymRightarrow}\isanewline}%
\SNIP{definition:selectABSSensor-----------7}{%
\ \ \ \ \ \ \ \ \ \ f\ {\isacharparenleft}{\kern0pt}{\isasymlambda}\ {\isacharparenleft}{\kern0pt}x{\isacharcolon}{\kern0pt}{\isacharcolon}{\kern0pt}{\isacharprime}{\kern0pt}{\isasymalpha}{\isacharparenright}{\kern0pt}\ {\isacharparenleft}{\kern0pt}{\isacharunderscore}{\kern0pt}{\isacharcolon}{\kern0pt}{\isacharcolon}{\kern0pt}{\isacharprime}{\kern0pt}{\isasymbeta}{\isacharparenright}{\kern0pt}{\isachardot}{\kern0pt}\ {\isasymlfloor}{\isasymlfloor}x{\isasymrfloor}{\isasymrfloor}{\isacharparenright}{\kern0pt}\ mb{\isacharparenright}{\kern0pt}{\isachardoublequoteclose}}%
\SNIP{definition:selectBrakeHose------------------0}{%
\setisabellecontext{Brake{\isacharunderscore}{\kern0pt}System}%
\isakeywordONE{definition}\isamarkupfalse%
\ select\isactrlsub B\isactrlsub r\isactrlsub a\isactrlsub k\isactrlsub e\isactrlsub H\isactrlsub o\isactrlsub s\isactrlsub e{\isasymS}{\isasymP}{\isasymE}{\isasymC}{\isasymI}{\isasymF}{\isasymI}{\isasymC}{\isasymA}{\isasymT}{\isasymI}{\isasymO}{\isasymN}{\isasymT}{\isasymY}{\isasymP}{\isasymE}\ {\isacharcolon}{\kern0pt}{\isacharcolon}{\kern0pt}\ {\isachardoublequoteopen}{\isacharparenleft}{\kern0pt}{\isacharparenleft}{\kern0pt}{\isacharprime}{\kern0pt}{\isasymalpha}\ {\isasymRightarrow}\ {\isacharprime}{\kern0pt}{\isasymbeta}\ {\isasymRightarrow}\ {\isasymlangle}{\isasymlangle}{\isacharprime}{\kern0pt}{\isasymalpha}{\isasymrangle}\isactrlsub {\isasymbottom}{\isasymrangle}\isactrlsub {\isasymbottom}{\isacharparenright}{\kern0pt}\ {\isasymRightarrow}\isanewline}%
\SNIP{definition:selectBrakeHose------------------1}{%
\ \ \ \ \ \ \ \ \ \ \ \ \ \ \ \ \ \ \ \ \ \ \ \ \ \ \ \ \ \ \ \ \ \ \ \ \ \ \ \ \ \ \ \ \ \ \ \ \ \ \ \ \ \ string\ {\isasymRightarrow}\ {\isacharprime}{\kern0pt}a{\isacharcolon}{\kern0pt}{\isacharcolon}{\kern0pt}null{\isacharparenright}{\kern0pt}\ {\isasymRightarrow}\isanewline}%
\SNIP{definition:selectBrakeHose------------------2}{%
\ \ \ \ \ \ \ \ \ \ \ \ \ \ \ \ \ \ \ \ \ \ \ \ \ \ \ \ \ \ \ \ \ \ \ \ \ \ \ \ \ \ \ \ \ \ \ \ \ \ \ \ {\isasymT}\isactrlsub B\isactrlsub r\isactrlsub a\isactrlsub k\isactrlsub e\isactrlsub H\isactrlsub o\isactrlsub s\isactrlsub e\ {\isasymRightarrow}\ {\isacharprime}{\kern0pt}a{\isachardoublequoteclose}\ \isakeywordTWO{where}\isanewline}%
\SNIP{definition:selectBrakeHose------------------3}{%
\ \ {\isachardoublequoteopen}select\isactrlsub B\isactrlsub r\isactrlsub a\isactrlsub k\isactrlsub e\isactrlsub H\isactrlsub o\isactrlsub s\isactrlsub e{\isasymS}{\isasymP}{\isasymE}{\isasymC}{\isasymI}{\isasymF}{\isasymI}{\isasymC}{\isasymA}{\isasymT}{\isasymI}{\isasymO}{\isasymN}{\isasymT}{\isasymY}{\isasymP}{\isasymE}\ f\ {\isasymequiv}\ {\isacharparenleft}{\kern0pt}{\isasymlambda}\ X{\isacharcolon}{\kern0pt}{\isacharcolon}{\kern0pt}{\isasymT}\isactrlsub B\isactrlsub r\isactrlsub a\isactrlsub k\isactrlsub e\isactrlsub H\isactrlsub o\isactrlsub s\isactrlsub e{\isachardot}{\kern0pt}\isanewline}%
\SNIP{definition:selectBrakeHose------------------4}{%
\ \ \ \ \ \ case\ X\ of\isanewline}%
\SNIP{definition:selectBrakeHose------------------5}{%
\ \ \ \ \ \ \ \ {\isacharparenleft}{\kern0pt}mk\isactrlsub B\isactrlsub r\isactrlsub a\isactrlsub k\isactrlsub e\isactrlsub H\isactrlsub o\isactrlsub s\isactrlsub e\ {\isacharparenleft}{\kern0pt}{\isacharunderscore}{\kern0pt}{\isacharcolon}{\kern0pt}{\isacharcolon}{\kern0pt}oid{\isacharparenright}{\kern0pt}\ {\isasymbottom}\ {\isacharunderscore}{\kern0pt}\ {\isacharunderscore}{\kern0pt}\ {\isacharunderscore}{\kern0pt}\ {\isacharunderscore}{\kern0pt}\ {\isacharunderscore}{\kern0pt}\ {\isacharunderscore}{\kern0pt}{\isacharparenright}{\kern0pt}\ \ \ {\isasymRightarrow}\ null\ {\isacharbar}{\kern0pt}\isanewline}%
\SNIP{definition:selectBrakeHose------------------6}{%
\ \ \ \ \ \ \ \ {\isacharparenleft}{\kern0pt}mk\isactrlsub B\isactrlsub r\isactrlsub a\isactrlsub k\isactrlsub e\isactrlsub H\isactrlsub o\isactrlsub s\isactrlsub e\ {\isacharparenleft}{\kern0pt}{\isacharunderscore}{\kern0pt}{\isacharcolon}{\kern0pt}{\isacharcolon}{\kern0pt}oid{\isacharparenright}{\kern0pt}\ {\isasymlfloor}mb{\isacharcolon}{\kern0pt}{\isacharcolon}{\kern0pt}string{\isasymrfloor}\ {\isacharunderscore}{\kern0pt}\ {\isacharunderscore}{\kern0pt}\ {\isacharunderscore}{\kern0pt}\ {\isacharunderscore}{\kern0pt}\ {\isacharunderscore}{\kern0pt}\ {\isacharunderscore}{\kern0pt}{\isacharparenright}{\kern0pt}\ {\isasymRightarrow}\isanewline}%
\SNIP{definition:selectBrakeHose------------------7}{%
\ \ \ \ \ \ \ \ \ \ f\ {\isacharparenleft}{\kern0pt}{\isasymlambda}\ {\isacharparenleft}{\kern0pt}x{\isacharcolon}{\kern0pt}{\isacharcolon}{\kern0pt}{\isacharprime}{\kern0pt}{\isasymalpha}{\isacharparenright}{\kern0pt}\ {\isacharparenleft}{\kern0pt}{\isacharunderscore}{\kern0pt}{\isacharcolon}{\kern0pt}{\isacharcolon}{\kern0pt}{\isacharprime}{\kern0pt}{\isasymbeta}{\isacharparenright}{\kern0pt}{\isachardot}{\kern0pt}\ {\isasymlfloor}{\isasymlfloor}x{\isasymrfloor}{\isasymrfloor}{\isacharparenright}{\kern0pt}\ mb{\isacharparenright}{\kern0pt}{\isachardoublequoteclose}}%
\SNIP{definition:selectBrakeHose-----------0}{%
\setisabellecontext{Brake{\isacharunderscore}{\kern0pt}System}%
\isakeywordONE{definition}\isamarkupfalse%
\ select\isactrlsub B\isactrlsub r\isactrlsub a\isactrlsub k\isactrlsub e\isactrlsub H\isactrlsub o\isactrlsub s\isactrlsub e{\isasymO}{\isasymE}{\isasymM}{\isacharunderscore}{\kern0pt}{\isasymN}{\isasymU}{\isasymM}{\isasymB}{\isasymE}{\isasymR}\ {\isacharcolon}{\kern0pt}{\isacharcolon}{\kern0pt}\ {\isachardoublequoteopen}{\isacharparenleft}{\kern0pt}{\isacharparenleft}{\kern0pt}{\isacharprime}{\kern0pt}{\isasymalpha}\ {\isasymRightarrow}\ {\isacharprime}{\kern0pt}{\isasymbeta}\ {\isasymRightarrow}\ {\isasymlangle}{\isasymlangle}{\isacharprime}{\kern0pt}{\isasymalpha}{\isasymrangle}\isactrlsub {\isasymbottom}{\isasymrangle}\isactrlsub {\isasymbottom}{\isacharparenright}{\kern0pt}\ {\isasymRightarrow}\isanewline}%
\SNIP{definition:selectBrakeHose-----------1}{%
\ \ \ \ \ \ \ \ \ \ \ \ \ \ \ \ \ \ \ \ \ \ \ \ \ \ \ \ \ \ \ \ \ \ \ \ \ \ \ \ \ \ \ \ \ \ \ \ int\ {\isasymRightarrow}\ {\isacharprime}{\kern0pt}a{\isacharcolon}{\kern0pt}{\isacharcolon}{\kern0pt}null{\isacharparenright}{\kern0pt}\ {\isasymRightarrow}\isanewline}%
\SNIP{definition:selectBrakeHose-----------2}{%
\ \ \ \ \ \ \ \ \ \ \ \ \ \ \ \ \ \ \ \ \ \ \ \ \ \ \ \ \ \ \ \ \ \ \ \ \ \ \ \ \ \ \ \ \ \ {\isasymT}\isactrlsub B\isactrlsub r\isactrlsub a\isactrlsub k\isactrlsub e\isactrlsub H\isactrlsub o\isactrlsub s\isactrlsub e\ {\isasymRightarrow}\ {\isacharprime}{\kern0pt}a{\isachardoublequoteclose}\ \isakeywordTWO{where}\isanewline}%
\SNIP{definition:selectBrakeHose-----------3}{%
\ \ {\isachardoublequoteopen}select\isactrlsub B\isactrlsub r\isactrlsub a\isactrlsub k\isactrlsub e\isactrlsub H\isactrlsub o\isactrlsub s\isactrlsub e{\isasymO}{\isasymE}{\isasymM}{\isacharunderscore}{\kern0pt}{\isasymN}{\isasymU}{\isasymM}{\isasymB}{\isasymE}{\isasymR}\ f\ {\isasymequiv}\ {\isacharparenleft}{\kern0pt}{\isasymlambda}\ X{\isacharcolon}{\kern0pt}{\isacharcolon}{\kern0pt}{\isasymT}\isactrlsub B\isactrlsub r\isactrlsub a\isactrlsub k\isactrlsub e\isactrlsub H\isactrlsub o\isactrlsub s\isactrlsub e{\isachardot}{\kern0pt}\isanewline}%
\SNIP{definition:selectBrakeHose-----------4}{%
\ \ \ \ \ \ case\ X\ of\isanewline}%
\SNIP{definition:selectBrakeHose-----------5}{%
\ \ \ \ \ \ \ \ {\isacharparenleft}{\kern0pt}mk\isactrlsub B\isactrlsub r\isactrlsub a\isactrlsub k\isactrlsub e\isactrlsub H\isactrlsub o\isactrlsub s\isactrlsub e\ {\isacharparenleft}{\kern0pt}{\isacharunderscore}{\kern0pt}{\isacharcolon}{\kern0pt}{\isacharcolon}{\kern0pt}oid{\isacharparenright}{\kern0pt}\ {\isacharunderscore}{\kern0pt}\ {\isasymbottom}\ {\isacharunderscore}{\kern0pt}\ {\isacharunderscore}{\kern0pt}\ {\isacharunderscore}{\kern0pt}\ {\isacharunderscore}{\kern0pt}\ {\isacharunderscore}{\kern0pt}{\isacharparenright}{\kern0pt}\ \ \ {\isasymRightarrow}\ null\ {\isacharbar}{\kern0pt}\isanewline}%
\SNIP{definition:selectBrakeHose-----------6}{%
\ \ \ \ \ \ \ \ {\isacharparenleft}{\kern0pt}mk\isactrlsub B\isactrlsub r\isactrlsub a\isactrlsub k\isactrlsub e\isactrlsub H\isactrlsub o\isactrlsub s\isactrlsub e\ {\isacharparenleft}{\kern0pt}{\isacharunderscore}{\kern0pt}{\isacharcolon}{\kern0pt}{\isacharcolon}{\kern0pt}oid{\isacharparenright}{\kern0pt}\ {\isacharunderscore}{\kern0pt}\ {\isasymlfloor}mb{\isacharcolon}{\kern0pt}{\isacharcolon}{\kern0pt}int{\isasymrfloor}\ {\isacharunderscore}{\kern0pt}\ {\isacharunderscore}{\kern0pt}\ {\isacharunderscore}{\kern0pt}\ {\isacharunderscore}{\kern0pt}\ {\isacharunderscore}{\kern0pt}{\isacharparenright}{\kern0pt}\ {\isasymRightarrow}\isanewline}%
\SNIP{definition:selectBrakeHose-----------7}{%
\ \ \ \ \ \ \ \ \ \ f\ {\isacharparenleft}{\kern0pt}{\isasymlambda}\ {\isacharparenleft}{\kern0pt}x{\isacharcolon}{\kern0pt}{\isacharcolon}{\kern0pt}{\isacharprime}{\kern0pt}{\isasymalpha}{\isacharparenright}{\kern0pt}\ {\isacharparenleft}{\kern0pt}{\isacharunderscore}{\kern0pt}{\isacharcolon}{\kern0pt}{\isacharcolon}{\kern0pt}{\isacharprime}{\kern0pt}{\isasymbeta}{\isacharparenright}{\kern0pt}{\isachardot}{\kern0pt}\ {\isasymlfloor}{\isasymlfloor}x{\isasymrfloor}{\isasymrfloor}{\isacharparenright}{\kern0pt}\ mb{\isacharparenright}{\kern0pt}{\isachardoublequoteclose}}%
\SNIP{definition:selectBrakeHose----------------0}{%
\setisabellecontext{Brake{\isacharunderscore}{\kern0pt}System}%
\isakeywordONE{definition}\isamarkupfalse%
\ select\isactrlsub B\isactrlsub r\isactrlsub a\isactrlsub k\isactrlsub e\isactrlsub H\isactrlsub o\isactrlsub s\isactrlsub e{\isasymF}{\isasymI}{\isasymT}{\isasymT}{\isasymI}{\isasymN}{\isasymG}{\isasymP}{\isasymO}{\isasymS}{\isasymI}{\isasymT}{\isasymI}{\isasymO}{\isasymN}\ {\isacharcolon}{\kern0pt}{\isacharcolon}{\kern0pt}\ {\isachardoublequoteopen}{\isacharparenleft}{\kern0pt}{\isacharparenleft}{\kern0pt}{\isacharprime}{\kern0pt}{\isasymalpha}\ {\isasymRightarrow}\ {\isacharprime}{\kern0pt}{\isasymbeta}\ {\isasymRightarrow}\ {\isasymlangle}{\isasymlangle}{\isacharprime}{\kern0pt}{\isasymalpha}{\isasymrangle}\isactrlsub {\isasymbottom}{\isasymrangle}\isactrlsub {\isasymbottom}{\isacharparenright}{\kern0pt}\ {\isasymRightarrow}\isanewline}%
\SNIP{definition:selectBrakeHose----------------1}{%
\ \ \ \ \ \ \ \ \ \ \ \ \ \ \ \ \ \ \ \ \ \ \ \ \ \ \ \ \ \ \ \ \ \ \ \ \ \ \ \ \ \ \ \ \ \ \ \ \ \ \ \ string\ {\isasymRightarrow}\ {\isacharprime}{\kern0pt}a{\isacharcolon}{\kern0pt}{\isacharcolon}{\kern0pt}null{\isacharparenright}{\kern0pt}\ {\isasymRightarrow}\isanewline}%
\SNIP{definition:selectBrakeHose----------------2}{%
\ \ \ \ \ \ \ \ \ \ \ \ \ \ \ \ \ \ \ \ \ \ \ \ \ \ \ \ \ \ \ \ \ \ \ \ \ \ \ \ \ \ \ \ \ \ \ \ \ \ {\isasymT}\isactrlsub B\isactrlsub r\isactrlsub a\isactrlsub k\isactrlsub e\isactrlsub H\isactrlsub o\isactrlsub s\isactrlsub e\ {\isasymRightarrow}\ {\isacharprime}{\kern0pt}a{\isachardoublequoteclose}\ \isakeywordTWO{where}\isanewline}%
\SNIP{definition:selectBrakeHose----------------3}{%
\ \ {\isachardoublequoteopen}select\isactrlsub B\isactrlsub r\isactrlsub a\isactrlsub k\isactrlsub e\isactrlsub H\isactrlsub o\isactrlsub s\isactrlsub e{\isasymF}{\isasymI}{\isasymT}{\isasymT}{\isasymI}{\isasymN}{\isasymG}{\isasymP}{\isasymO}{\isasymS}{\isasymI}{\isasymT}{\isasymI}{\isasymO}{\isasymN}\ f\ {\isasymequiv}\ {\isacharparenleft}{\kern0pt}{\isasymlambda}\ X{\isacharcolon}{\kern0pt}{\isacharcolon}{\kern0pt}{\isasymT}\isactrlsub B\isactrlsub r\isactrlsub a\isactrlsub k\isactrlsub e\isactrlsub H\isactrlsub o\isactrlsub s\isactrlsub e{\isachardot}{\kern0pt}\isanewline}%
\SNIP{definition:selectBrakeHose----------------4}{%
\ \ \ \ \ \ case\ X\ of\isanewline}%
\SNIP{definition:selectBrakeHose----------------5}{%
\ \ \ \ \ \ \ \ {\isacharparenleft}{\kern0pt}mk\isactrlsub B\isactrlsub r\isactrlsub a\isactrlsub k\isactrlsub e\isactrlsub H\isactrlsub o\isactrlsub s\isactrlsub e\ {\isacharparenleft}{\kern0pt}{\isacharunderscore}{\kern0pt}{\isacharcolon}{\kern0pt}{\isacharcolon}{\kern0pt}oid{\isacharparenright}{\kern0pt}\ {\isacharunderscore}{\kern0pt}\ {\isacharunderscore}{\kern0pt}\ {\isasymbottom}\ {\isacharunderscore}{\kern0pt}\ {\isacharunderscore}{\kern0pt}\ {\isacharunderscore}{\kern0pt}\ {\isacharunderscore}{\kern0pt}{\isacharparenright}{\kern0pt}\ \ \ {\isasymRightarrow}\ null\ {\isacharbar}{\kern0pt}\isanewline}%
\SNIP{definition:selectBrakeHose----------------6}{%
\ \ \ \ \ \ \ \ {\isacharparenleft}{\kern0pt}mk\isactrlsub B\isactrlsub r\isactrlsub a\isactrlsub k\isactrlsub e\isactrlsub H\isactrlsub o\isactrlsub s\isactrlsub e\ {\isacharparenleft}{\kern0pt}{\isacharunderscore}{\kern0pt}{\isacharcolon}{\kern0pt}{\isacharcolon}{\kern0pt}oid{\isacharparenright}{\kern0pt}\ {\isacharunderscore}{\kern0pt}\ {\isacharunderscore}{\kern0pt}\ {\isasymlfloor}mb{\isacharcolon}{\kern0pt}{\isacharcolon}{\kern0pt}string{\isasymrfloor}\ {\isacharunderscore}{\kern0pt}\ {\isacharunderscore}{\kern0pt}\ {\isacharunderscore}{\kern0pt}\ {\isacharunderscore}{\kern0pt}{\isacharparenright}{\kern0pt}\ {\isasymRightarrow}\isanewline}%
\SNIP{definition:selectBrakeHose----------------7}{%
\ \ \ \ \ \ \ \ \ \ f\ {\isacharparenleft}{\kern0pt}{\isasymlambda}\ {\isacharparenleft}{\kern0pt}x{\isacharcolon}{\kern0pt}{\isacharcolon}{\kern0pt}{\isacharprime}{\kern0pt}{\isasymalpha}{\isacharparenright}{\kern0pt}\ {\isacharparenleft}{\kern0pt}{\isacharunderscore}{\kern0pt}{\isacharcolon}{\kern0pt}{\isacharcolon}{\kern0pt}{\isacharprime}{\kern0pt}{\isasymbeta}{\isacharparenright}{\kern0pt}{\isachardot}{\kern0pt}\ {\isasymlfloor}{\isasymlfloor}x{\isasymrfloor}{\isasymrfloor}{\isacharparenright}{\kern0pt}\ mb{\isacharparenright}{\kern0pt}{\isachardoublequoteclose}}%
\SNIP{definition:selectBrakeHose---0}{%
\setisabellecontext{Brake{\isacharunderscore}{\kern0pt}System}%
\isakeywordONE{definition}\isamarkupfalse%
\ select\isactrlsub B\isactrlsub r\isactrlsub a\isactrlsub k\isactrlsub e\isactrlsub H\isactrlsub o\isactrlsub s\isactrlsub e{\isasymI}{\isasymD}\ {\isacharcolon}{\kern0pt}{\isacharcolon}{\kern0pt}\ {\isachardoublequoteopen}{\isacharparenleft}{\kern0pt}{\isacharparenleft}{\kern0pt}{\isacharprime}{\kern0pt}{\isasymalpha}\ {\isasymRightarrow}\ {\isacharprime}{\kern0pt}{\isasymbeta}\ {\isasymRightarrow}\ {\isasymlangle}\ \ {\isasymlangle}{\isacharprime}{\kern0pt}{\isasymalpha}{\isasymrangle}\isactrlsub {\isasymbottom}{\isasymrangle}\isactrlsub {\isasymbottom}{\isacharparenright}{\kern0pt}\ {\isasymRightarrow}\isanewline}%
\SNIP{definition:selectBrakeHose---1}{%
\ \ \ \ \ \ \ \ \ \ \ \ \ \ \ \ \ \ \ \ \ \ \ \ \ \ \ \ \ \ \ \ \ \ \ \ string\ {\isasymRightarrow}\ {\isacharprime}{\kern0pt}a{\isacharcolon}{\kern0pt}{\isacharcolon}{\kern0pt}null{\isacharparenright}{\kern0pt}\ {\isasymRightarrow}\isanewline}%
\SNIP{definition:selectBrakeHose---2}{%
\ \ \ \ \ \ \ \ \ \ \ \ \ \ \ \ \ \ \ \ \ \ \ \ \ \ \ \ \ \ \ \ \ \ {\isasymT}\isactrlsub B\isactrlsub r\isactrlsub a\isactrlsub k\isactrlsub e\isactrlsub H\isactrlsub o\isactrlsub s\isactrlsub e\ {\isasymRightarrow}\ {\isacharprime}{\kern0pt}a{\isachardoublequoteclose}\ \isakeywordTWO{where}\isanewline}%
\SNIP{definition:selectBrakeHose---3}{%
\ \ {\isachardoublequoteopen}select\isactrlsub B\isactrlsub r\isactrlsub a\isactrlsub k\isactrlsub e\isactrlsub H\isactrlsub o\isactrlsub s\isactrlsub e{\isasymI}{\isasymD}\ f\ {\isasymequiv}\ {\isacharparenleft}{\kern0pt}{\isasymlambda}\ X{\isacharcolon}{\kern0pt}{\isacharcolon}{\kern0pt}{\isasymT}\isactrlsub B\isactrlsub r\isactrlsub a\isactrlsub k\isactrlsub e\isactrlsub H\isactrlsub o\isactrlsub s\isactrlsub e{\isachardot}{\kern0pt}\isanewline}%
\SNIP{definition:selectBrakeHose---4}{%
\ \ \ \ \ \ case\ X\ of\isanewline}%
\SNIP{definition:selectBrakeHose---5}{%
\ \ \ \ \ \ \ \ {\isacharparenleft}{\kern0pt}mk\isactrlsub B\isactrlsub r\isactrlsub a\isactrlsub k\isactrlsub e\isactrlsub H\isactrlsub o\isactrlsub s\isactrlsub e\ {\isacharparenleft}{\kern0pt}{\isacharunderscore}{\kern0pt}{\isacharcolon}{\kern0pt}{\isacharcolon}{\kern0pt}oid{\isacharparenright}{\kern0pt}\ {\isacharunderscore}{\kern0pt}\ {\isacharunderscore}{\kern0pt}\ {\isacharunderscore}{\kern0pt}\ {\isasymbottom}\ {\isacharunderscore}{\kern0pt}\ {\isacharunderscore}{\kern0pt}\ {\isacharunderscore}{\kern0pt}{\isacharparenright}{\kern0pt}\ \ \ {\isasymRightarrow}\ null\ {\isacharbar}{\kern0pt}\isanewline}%
\SNIP{definition:selectBrakeHose---6}{%
\ \ \ \ \ \ \ \ {\isacharparenleft}{\kern0pt}mk\isactrlsub B\isactrlsub r\isactrlsub a\isactrlsub k\isactrlsub e\isactrlsub H\isactrlsub o\isactrlsub s\isactrlsub e\ {\isacharparenleft}{\kern0pt}{\isacharunderscore}{\kern0pt}{\isacharcolon}{\kern0pt}{\isacharcolon}{\kern0pt}oid{\isacharparenright}{\kern0pt}\ {\isacharunderscore}{\kern0pt}\ {\isacharunderscore}{\kern0pt}\ {\isacharunderscore}{\kern0pt}\ {\isasymlfloor}mb{\isacharcolon}{\kern0pt}{\isacharcolon}{\kern0pt}string{\isasymrfloor}\ {\isacharunderscore}{\kern0pt}\ {\isacharunderscore}{\kern0pt}\ {\isacharunderscore}{\kern0pt}{\isacharparenright}{\kern0pt}\ {\isasymRightarrow}\isanewline}%
\SNIP{definition:selectBrakeHose---7}{%
\ \ \ \ \ \ \ \ \ \ f\ {\isacharparenleft}{\kern0pt}{\isasymlambda}\ {\isacharparenleft}{\kern0pt}x{\isacharcolon}{\kern0pt}{\isacharcolon}{\kern0pt}{\isacharprime}{\kern0pt}{\isasymalpha}{\isacharparenright}{\kern0pt}\ {\isacharparenleft}{\kern0pt}{\isacharunderscore}{\kern0pt}{\isacharcolon}{\kern0pt}{\isacharcolon}{\kern0pt}{\isacharprime}{\kern0pt}{\isasymbeta}{\isacharparenright}{\kern0pt}{\isachardot}{\kern0pt}\ {\isasymlfloor}{\isasymlfloor}x{\isasymrfloor}{\isasymrfloor}{\isacharparenright}{\kern0pt}\ mb{\isacharparenright}{\kern0pt}{\isachardoublequoteclose}}%
\SNIP{definition:selectBrakeHose----------1-0}{%
\setisabellecontext{Brake{\isacharunderscore}{\kern0pt}System}%
\isakeywordONE{definition}\isamarkupfalse%
\ select\isactrlsub B\isactrlsub r\isactrlsub a\isactrlsub k\isactrlsub e\isactrlsub H\isactrlsub o\isactrlsub s\isactrlsub e{\isasymT}{\isasymH}{\isasymR}{\isasymE}{\isasymA}{\isasymD}{\isasymS}{\isasymI}{\isasymZ}{\isasymE}{\isadigit{1}}\ {\isacharcolon}{\kern0pt}{\isacharcolon}{\kern0pt}\ {\isachardoublequoteopen}{\isacharparenleft}{\kern0pt}{\isacharparenleft}{\kern0pt}{\isacharprime}{\kern0pt}{\isasymalpha}\ {\isasymRightarrow}\ {\isacharprime}{\kern0pt}{\isasymbeta}\ {\isasymRightarrow}\ {\isasymlangle}{\isasymlangle}{\isacharprime}{\kern0pt}{\isasymalpha}{\isasymrangle}\isactrlsub {\isasymbottom}{\isasymrangle}\isactrlsub {\isasymbottom}{\isacharparenright}{\kern0pt}\ {\isasymRightarrow}\isanewline}%
\SNIP{definition:selectBrakeHose----------1-1}{%
\ \ \ \ \ \ \ \ \ \ \ \ \ \ \ \ \ \ \ \ \ \ \ \ \ \ \ \ \ \ \ \ \ \ \ \ \ \ \ \ \ \ \ \ \ \ \ \ string\ {\isasymRightarrow}\ {\isacharprime}{\kern0pt}a{\isacharcolon}{\kern0pt}{\isacharcolon}{\kern0pt}null{\isacharparenright}{\kern0pt}\ {\isasymRightarrow}\isanewline}%
\SNIP{definition:selectBrakeHose----------1-2}{%
\ \ \ \ \ \ \ \ \ \ \ \ \ \ \ \ \ \ \ \ \ \ \ \ \ \ \ \ \ \ \ \ \ \ \ \ \ \ \ \ \ \ \ \ \ \ {\isasymT}\isactrlsub B\isactrlsub r\isactrlsub a\isactrlsub k\isactrlsub e\isactrlsub H\isactrlsub o\isactrlsub s\isactrlsub e\ {\isasymRightarrow}\ {\isacharprime}{\kern0pt}a{\isachardoublequoteclose}\ \isakeywordTWO{where}\isanewline}%
\SNIP{definition:selectBrakeHose----------1-3}{%
\ \ {\isachardoublequoteopen}select\isactrlsub B\isactrlsub r\isactrlsub a\isactrlsub k\isactrlsub e\isactrlsub H\isactrlsub o\isactrlsub s\isactrlsub e{\isasymT}{\isasymH}{\isasymR}{\isasymE}{\isasymA}{\isasymD}{\isasymS}{\isasymI}{\isasymZ}{\isasymE}{\isadigit{1}}\ f\ {\isasymequiv}\ {\isacharparenleft}{\kern0pt}{\isasymlambda}\ X{\isacharcolon}{\kern0pt}{\isacharcolon}{\kern0pt}{\isasymT}\isactrlsub B\isactrlsub r\isactrlsub a\isactrlsub k\isactrlsub e\isactrlsub H\isactrlsub o\isactrlsub s\isactrlsub e{\isachardot}{\kern0pt}\isanewline}%
\SNIP{definition:selectBrakeHose----------1-4}{%
\ \ \ \ \ \ case\ X\ of\isanewline}%
\SNIP{definition:selectBrakeHose----------1-5}{%
\ \ \ \ \ \ \ \ {\isacharparenleft}{\kern0pt}mk\isactrlsub B\isactrlsub r\isactrlsub a\isactrlsub k\isactrlsub e\isactrlsub H\isactrlsub o\isactrlsub s\isactrlsub e\ {\isacharparenleft}{\kern0pt}{\isacharunderscore}{\kern0pt}{\isacharcolon}{\kern0pt}{\isacharcolon}{\kern0pt}oid{\isacharparenright}{\kern0pt}\ {\isacharunderscore}{\kern0pt}\ {\isacharunderscore}{\kern0pt}\ {\isacharunderscore}{\kern0pt}\ {\isacharunderscore}{\kern0pt}\ {\isasymbottom}\ {\isacharunderscore}{\kern0pt}\ {\isacharunderscore}{\kern0pt}{\isacharparenright}{\kern0pt}\ \ \ {\isasymRightarrow}\ null\ {\isacharbar}{\kern0pt}\isanewline}%
\SNIP{definition:selectBrakeHose----------1-6}{%
\ \ \ \ \ \ \ \ {\isacharparenleft}{\kern0pt}mk\isactrlsub B\isactrlsub r\isactrlsub a\isactrlsub k\isactrlsub e\isactrlsub H\isactrlsub o\isactrlsub s\isactrlsub e\ {\isacharparenleft}{\kern0pt}{\isacharunderscore}{\kern0pt}{\isacharcolon}{\kern0pt}{\isacharcolon}{\kern0pt}oid{\isacharparenright}{\kern0pt}\ {\isacharunderscore}{\kern0pt}\ {\isacharunderscore}{\kern0pt}\ {\isacharunderscore}{\kern0pt}\ {\isacharunderscore}{\kern0pt}\ {\isasymlfloor}mb{\isacharcolon}{\kern0pt}{\isacharcolon}{\kern0pt}string{\isasymrfloor}\ {\isacharunderscore}{\kern0pt}\ {\isacharunderscore}{\kern0pt}{\isacharparenright}{\kern0pt}\ {\isasymRightarrow}\isanewline}%
\SNIP{definition:selectBrakeHose----------1-7}{%
\ \ \ \ \ \ \ \ \ \ f\ {\isacharparenleft}{\kern0pt}{\isasymlambda}\ {\isacharparenleft}{\kern0pt}x{\isacharcolon}{\kern0pt}{\isacharcolon}{\kern0pt}{\isacharprime}{\kern0pt}{\isasymalpha}{\isacharparenright}{\kern0pt}\ {\isacharparenleft}{\kern0pt}{\isacharunderscore}{\kern0pt}{\isacharcolon}{\kern0pt}{\isacharcolon}{\kern0pt}{\isacharprime}{\kern0pt}{\isasymbeta}{\isacharparenright}{\kern0pt}{\isachardot}{\kern0pt}\ {\isasymlfloor}{\isasymlfloor}x{\isasymrfloor}{\isasymrfloor}{\isacharparenright}{\kern0pt}\ mb{\isacharparenright}{\kern0pt}{\isachardoublequoteclose}}%
\SNIP{definition:selectBrakeHose----------2-0}{%
\setisabellecontext{Brake{\isacharunderscore}{\kern0pt}System}%
\isakeywordONE{definition}\isamarkupfalse%
\ select\isactrlsub B\isactrlsub r\isactrlsub a\isactrlsub k\isactrlsub e\isactrlsub H\isactrlsub o\isactrlsub s\isactrlsub e{\isasymT}{\isasymH}{\isasymR}{\isasymE}{\isasymA}{\isasymD}{\isasymS}{\isasymI}{\isasymZ}{\isasymE}{\isadigit{2}}\ {\isacharcolon}{\kern0pt}{\isacharcolon}{\kern0pt}\ {\isachardoublequoteopen}{\isacharparenleft}{\kern0pt}{\isacharparenleft}{\kern0pt}{\isacharprime}{\kern0pt}{\isasymalpha}\ {\isasymRightarrow}\ {\isacharprime}{\kern0pt}{\isasymbeta}\ {\isasymRightarrow}\ {\isasymlangle}{\isasymlangle}{\isacharprime}{\kern0pt}{\isasymalpha}{\isasymrangle}\isactrlsub {\isasymbottom}{\isasymrangle}\isactrlsub {\isasymbottom}{\isacharparenright}{\kern0pt}\ {\isasymRightarrow}\isanewline}%
\SNIP{definition:selectBrakeHose----------2-1}{%
\ \ \ \ \ \ \ \ \ \ \ \ \ \ \ \ \ \ \ \ \ \ \ \ \ \ \ \ \ \ \ \ \ \ \ \ \ \ \ \ \ \ \ \ \ \ \ \ string\ {\isasymRightarrow}\ {\isacharprime}{\kern0pt}a{\isacharcolon}{\kern0pt}{\isacharcolon}{\kern0pt}null{\isacharparenright}{\kern0pt}\ {\isasymRightarrow}\isanewline}%
\SNIP{definition:selectBrakeHose----------2-2}{%
\ \ \ \ \ \ \ \ \ \ \ \ \ \ \ \ \ \ \ \ \ \ \ \ \ \ \ \ \ \ \ \ \ \ \ \ \ \ \ \ \ \ \ \ \ \ {\isasymT}\isactrlsub B\isactrlsub r\isactrlsub a\isactrlsub k\isactrlsub e\isactrlsub H\isactrlsub o\isactrlsub s\isactrlsub e\ {\isasymRightarrow}\ {\isacharprime}{\kern0pt}a{\isachardoublequoteclose}\ \isakeywordTWO{where}\isanewline}%
\SNIP{definition:selectBrakeHose----------2-3}{%
\ \ {\isachardoublequoteopen}select\isactrlsub B\isactrlsub r\isactrlsub a\isactrlsub k\isactrlsub e\isactrlsub H\isactrlsub o\isactrlsub s\isactrlsub e{\isasymT}{\isasymH}{\isasymR}{\isasymE}{\isasymA}{\isasymD}{\isasymS}{\isasymI}{\isasymZ}{\isasymE}{\isadigit{2}}\ f\ {\isasymequiv}\ {\isacharparenleft}{\kern0pt}{\isasymlambda}\ X{\isacharcolon}{\kern0pt}{\isacharcolon}{\kern0pt}{\isasymT}\isactrlsub B\isactrlsub r\isactrlsub a\isactrlsub k\isactrlsub e\isactrlsub H\isactrlsub o\isactrlsub s\isactrlsub e{\isachardot}{\kern0pt}\isanewline}%
\SNIP{definition:selectBrakeHose----------2-4}{%
\ \ \ \ \ \ case\ X\ of\isanewline}%
\SNIP{definition:selectBrakeHose----------2-5}{%
\ \ \ \ \ \ \ \ {\isacharparenleft}{\kern0pt}mk\isactrlsub B\isactrlsub r\isactrlsub a\isactrlsub k\isactrlsub e\isactrlsub H\isactrlsub o\isactrlsub s\isactrlsub e\ {\isacharparenleft}{\kern0pt}{\isacharunderscore}{\kern0pt}{\isacharcolon}{\kern0pt}{\isacharcolon}{\kern0pt}oid{\isacharparenright}{\kern0pt}\ {\isacharunderscore}{\kern0pt}\ {\isacharunderscore}{\kern0pt}\ {\isacharunderscore}{\kern0pt}\ {\isacharunderscore}{\kern0pt}\ {\isacharunderscore}{\kern0pt}\ {\isasymbottom}\ {\isacharunderscore}{\kern0pt}{\isacharparenright}{\kern0pt}\ \ \ {\isasymRightarrow}\ null\ {\isacharbar}{\kern0pt}\isanewline}%
\SNIP{definition:selectBrakeHose----------2-6}{%
\ \ \ \ \ \ \ \ {\isacharparenleft}{\kern0pt}mk\isactrlsub B\isactrlsub r\isactrlsub a\isactrlsub k\isactrlsub e\isactrlsub H\isactrlsub o\isactrlsub s\isactrlsub e\ {\isacharparenleft}{\kern0pt}{\isacharunderscore}{\kern0pt}{\isacharcolon}{\kern0pt}{\isacharcolon}{\kern0pt}oid{\isacharparenright}{\kern0pt}\ {\isacharunderscore}{\kern0pt}\ {\isacharunderscore}{\kern0pt}\ {\isacharunderscore}{\kern0pt}\ {\isacharunderscore}{\kern0pt}\ {\isacharunderscore}{\kern0pt}\ {\isasymlfloor}mb{\isacharcolon}{\kern0pt}{\isacharcolon}{\kern0pt}string{\isasymrfloor}\ {\isacharunderscore}{\kern0pt}{\isacharparenright}{\kern0pt}\ {\isasymRightarrow}\isanewline}%
\SNIP{definition:selectBrakeHose----------2-7}{%
\ \ \ \ \ \ \ \ \ \ f\ {\isacharparenleft}{\kern0pt}{\isasymlambda}\ {\isacharparenleft}{\kern0pt}x{\isacharcolon}{\kern0pt}{\isacharcolon}{\kern0pt}{\isacharprime}{\kern0pt}{\isasymalpha}{\isacharparenright}{\kern0pt}\ {\isacharparenleft}{\kern0pt}{\isacharunderscore}{\kern0pt}{\isacharcolon}{\kern0pt}{\isacharcolon}{\kern0pt}{\isacharprime}{\kern0pt}{\isasymbeta}{\isacharparenright}{\kern0pt}{\isachardot}{\kern0pt}\ {\isasymlfloor}{\isasymlfloor}x{\isasymrfloor}{\isasymrfloor}{\isacharparenright}{\kern0pt}\ mb{\isacharparenright}{\kern0pt}{\isachardoublequoteclose}}%
\SNIP{definition:selectBrakeHose-----------0}{%
\setisabellecontext{Brake{\isacharunderscore}{\kern0pt}System}%
\isakeywordONE{definition}\isamarkupfalse%
\ select\isactrlsub B\isactrlsub r\isactrlsub a\isactrlsub k\isactrlsub e\isactrlsub H\isactrlsub o\isactrlsub s\isactrlsub e{\isasymL}{\isasymE}{\isasymN}{\isasymG}{\isasymT}{\isasymH}{\isasymI}{\isasymN}{\isasymM}{\isasymM}\ {\isacharcolon}{\kern0pt}{\isacharcolon}{\kern0pt}\ {\isachardoublequoteopen}{\isacharparenleft}{\kern0pt}{\isacharparenleft}{\kern0pt}{\isacharprime}{\kern0pt}{\isasymalpha}\ {\isasymRightarrow}\ {\isacharprime}{\kern0pt}{\isasymbeta}\ {\isasymRightarrow}\ {\isasymlangle}{\isasymlangle}{\isacharprime}{\kern0pt}{\isasymalpha}{\isasymrangle}\isactrlsub {\isasymbottom}{\isasymrangle}\isactrlsub {\isasymbottom}{\isacharparenright}{\kern0pt}\ {\isasymRightarrow}\isanewline}%
\SNIP{definition:selectBrakeHose-----------1}{%
\ \ \ \ \ \ \ \ \ \ \ \ \ \ \ \ \ \ \ \ \ \ \ \ \ \ \ \ \ \ \ \ \ \ \ \ \ \ \ \ \ \ \ \ \ \ \ \ int\ {\isasymRightarrow}\ {\isacharprime}{\kern0pt}a{\isacharcolon}{\kern0pt}{\isacharcolon}{\kern0pt}null{\isacharparenright}{\kern0pt}\ {\isasymRightarrow}\isanewline}%
\SNIP{definition:selectBrakeHose-----------2}{%
\ \ \ \ \ \ \ \ \ \ \ \ \ \ \ \ \ \ \ \ \ \ \ \ \ \ \ \ \ \ \ \ \ \ \ \ \ \ \ \ \ \ \ \ \ \ {\isasymT}\isactrlsub B\isactrlsub r\isactrlsub a\isactrlsub k\isactrlsub e\isactrlsub H\isactrlsub o\isactrlsub s\isactrlsub e\ {\isasymRightarrow}\ {\isacharprime}{\kern0pt}a{\isachardoublequoteclose}\ \isakeywordTWO{where}\isanewline}%
\SNIP{definition:selectBrakeHose-----------3}{%
\ \ {\isachardoublequoteopen}select\isactrlsub B\isactrlsub r\isactrlsub a\isactrlsub k\isactrlsub e\isactrlsub H\isactrlsub o\isactrlsub s\isactrlsub e{\isasymL}{\isasymE}{\isasymN}{\isasymG}{\isasymT}{\isasymH}{\isasymI}{\isasymN}{\isasymM}{\isasymM}\ f\ {\isasymequiv}\ {\isacharparenleft}{\kern0pt}{\isasymlambda}\ X{\isacharcolon}{\kern0pt}{\isacharcolon}{\kern0pt}{\isasymT}\isactrlsub B\isactrlsub r\isactrlsub a\isactrlsub k\isactrlsub e\isactrlsub H\isactrlsub o\isactrlsub s\isactrlsub e{\isachardot}{\kern0pt}\isanewline}%
\SNIP{definition:selectBrakeHose-----------4}{%
\ \ \ \ \ \ case\ X\ of\isanewline}%
\SNIP{definition:selectBrakeHose-----------5}{%
\ \ \ \ \ \ \ \ {\isacharparenleft}{\kern0pt}mk\isactrlsub B\isactrlsub r\isactrlsub a\isactrlsub k\isactrlsub e\isactrlsub H\isactrlsub o\isactrlsub s\isactrlsub e\ {\isacharparenleft}{\kern0pt}{\isacharunderscore}{\kern0pt}{\isacharcolon}{\kern0pt}{\isacharcolon}{\kern0pt}oid{\isacharparenright}{\kern0pt}\ {\isacharunderscore}{\kern0pt}\ {\isacharunderscore}{\kern0pt}\ {\isacharunderscore}{\kern0pt}\ {\isacharunderscore}{\kern0pt}\ {\isacharunderscore}{\kern0pt}\ {\isacharunderscore}{\kern0pt}\ {\isasymbottom}{\isacharparenright}{\kern0pt}\ \ \ {\isasymRightarrow}\ null\ {\isacharbar}{\kern0pt}\isanewline}%
\SNIP{definition:selectBrakeHose-----------6}{%
\ \ \ \ \ \ \ \ {\isacharparenleft}{\kern0pt}mk\isactrlsub B\isactrlsub r\isactrlsub a\isactrlsub k\isactrlsub e\isactrlsub H\isactrlsub o\isactrlsub s\isactrlsub e\ {\isacharparenleft}{\kern0pt}{\isacharunderscore}{\kern0pt}{\isacharcolon}{\kern0pt}{\isacharcolon}{\kern0pt}oid{\isacharparenright}{\kern0pt}\ {\isacharunderscore}{\kern0pt}\ {\isacharunderscore}{\kern0pt}\ {\isacharunderscore}{\kern0pt}\ {\isacharunderscore}{\kern0pt}\ {\isacharunderscore}{\kern0pt}\ {\isacharunderscore}{\kern0pt}\ {\isasymlfloor}mb{\isacharcolon}{\kern0pt}{\isacharcolon}{\kern0pt}int{\isasymrfloor}{\isacharparenright}{\kern0pt}\ {\isasymRightarrow}\isanewline}%
\SNIP{definition:selectBrakeHose-----------7}{%
\ \ \ \ \ \ \ \ \ \ f\ {\isacharparenleft}{\kern0pt}{\isasymlambda}\ {\isacharparenleft}{\kern0pt}x{\isacharcolon}{\kern0pt}{\isacharcolon}{\kern0pt}{\isacharprime}{\kern0pt}{\isasymalpha}{\isacharparenright}{\kern0pt}\ {\isacharparenleft}{\kern0pt}{\isacharunderscore}{\kern0pt}{\isacharcolon}{\kern0pt}{\isacharcolon}{\kern0pt}{\isacharprime}{\kern0pt}{\isasymbeta}{\isacharparenright}{\kern0pt}{\isachardot}{\kern0pt}\ {\isasymlfloor}{\isasymlfloor}x{\isasymrfloor}{\isasymrfloor}{\isacharparenright}{\kern0pt}\ mb{\isacharparenright}{\kern0pt}{\isachardoublequoteclose}}%
\SNIP{definition:selectBrakeDisk------------------0}{%
\setisabellecontext{Brake{\isacharunderscore}{\kern0pt}System}%
\isakeywordONE{definition}\isamarkupfalse%
\ select\isactrlsub B\isactrlsub r\isactrlsub a\isactrlsub k\isactrlsub e\isactrlsub D\isactrlsub i\isactrlsub s\isactrlsub k{\isasymS}{\isasymP}{\isasymE}{\isasymC}{\isasymI}{\isasymF}{\isasymI}{\isasymC}{\isasymA}{\isasymT}{\isasymI}{\isasymO}{\isasymN}{\isasymT}{\isasymY}{\isasymP}{\isasymE}\ {\isacharcolon}{\kern0pt}{\isacharcolon}{\kern0pt}\ {\isachardoublequoteopen}{\isacharparenleft}{\kern0pt}{\isacharparenleft}{\kern0pt}{\isacharprime}{\kern0pt}{\isasymalpha}\ {\isasymRightarrow}\ {\isacharprime}{\kern0pt}{\isasymbeta}\ {\isasymRightarrow}\ {\isasymlangle}{\isasymlangle}{\isacharprime}{\kern0pt}{\isasymalpha}{\isasymrangle}\isactrlsub {\isasymbottom}{\isasymrangle}\isactrlsub {\isasymbottom}{\isacharparenright}{\kern0pt}\ {\isasymRightarrow}\isanewline}%
\SNIP{definition:selectBrakeDisk------------------1}{%
\ \ \ \ \ \ \ \ \ \ \ \ \ \ \ \ \ \ \ \ \ \ \ \ \ \ \ \ \ \ \ \ \ \ \ \ \ \ \ \ \ \ \ \ \ \ \ \ \ \ \ \ \ \ string\ {\isasymRightarrow}\ {\isacharprime}{\kern0pt}a{\isacharcolon}{\kern0pt}{\isacharcolon}{\kern0pt}null{\isacharparenright}{\kern0pt}\ {\isasymRightarrow}\isanewline}%
\SNIP{definition:selectBrakeDisk------------------2}{%
\ \ \ \ \ \ \ \ \ \ \ \ \ \ \ \ \ \ \ \ \ \ \ \ \ \ \ \ \ \ \ \ \ \ \ \ \ \ \ \ \ \ \ \ \ \ \ \ \ \ \ \ {\isasymT}\isactrlsub B\isactrlsub r\isactrlsub a\isactrlsub k\isactrlsub e\isactrlsub D\isactrlsub i\isactrlsub s\isactrlsub k\ {\isasymRightarrow}\ {\isacharprime}{\kern0pt}a{\isachardoublequoteclose}\ \isakeywordTWO{where}\isanewline}%
\SNIP{definition:selectBrakeDisk------------------3}{%
\ \ {\isachardoublequoteopen}select\isactrlsub B\isactrlsub r\isactrlsub a\isactrlsub k\isactrlsub e\isactrlsub D\isactrlsub i\isactrlsub s\isactrlsub k{\isasymS}{\isasymP}{\isasymE}{\isasymC}{\isasymI}{\isasymF}{\isasymI}{\isasymC}{\isasymA}{\isasymT}{\isasymI}{\isasymO}{\isasymN}{\isasymT}{\isasymY}{\isasymP}{\isasymE}\ f\ {\isasymequiv}\ {\isacharparenleft}{\kern0pt}{\isasymlambda}\ X{\isacharcolon}{\kern0pt}{\isacharcolon}{\kern0pt}{\isasymT}\isactrlsub B\isactrlsub r\isactrlsub a\isactrlsub k\isactrlsub e\isactrlsub D\isactrlsub i\isactrlsub s\isactrlsub k{\isachardot}{\kern0pt}\isanewline}%
\SNIP{definition:selectBrakeDisk------------------4}{%
\ \ \ \ \ \ case\ X\ of\isanewline}%
\SNIP{definition:selectBrakeDisk------------------5}{%
\ \ \ \ \ \ \ \ {\isacharparenleft}{\kern0pt}mk\isactrlsub B\isactrlsub r\isactrlsub a\isactrlsub k\isactrlsub e\isactrlsub D\isactrlsub i\isactrlsub s\isactrlsub k\ {\isacharparenleft}{\kern0pt}{\isacharunderscore}{\kern0pt}{\isacharcolon}{\kern0pt}{\isacharcolon}{\kern0pt}oid{\isacharparenright}{\kern0pt}\ {\isasymbottom}\ {\isacharunderscore}{\kern0pt}\ {\isacharunderscore}{\kern0pt}\ {\isacharunderscore}{\kern0pt}\ {\isacharunderscore}{\kern0pt}\ {\isacharunderscore}{\kern0pt}\ {\isacharunderscore}{\kern0pt}\ {\isacharunderscore}{\kern0pt}\ {\isacharunderscore}{\kern0pt}\ {\isacharunderscore}{\kern0pt}\ {\isacharunderscore}{\kern0pt}\ {\isacharunderscore}{\kern0pt}{\isacharparenright}{\kern0pt}\ \ \ {\isasymRightarrow}\ null\ {\isacharbar}{\kern0pt}\isanewline}%
\SNIP{definition:selectBrakeDisk------------------6}{%
\ \ \ \ \ \ \ \ {\isacharparenleft}{\kern0pt}mk\isactrlsub B\isactrlsub r\isactrlsub a\isactrlsub k\isactrlsub e\isactrlsub D\isactrlsub i\isactrlsub s\isactrlsub k\ {\isacharparenleft}{\kern0pt}{\isacharunderscore}{\kern0pt}{\isacharcolon}{\kern0pt}{\isacharcolon}{\kern0pt}oid{\isacharparenright}{\kern0pt}\ {\isasymlfloor}mb{\isacharcolon}{\kern0pt}{\isacharcolon}{\kern0pt}string{\isasymrfloor}\ {\isacharunderscore}{\kern0pt}\ {\isacharunderscore}{\kern0pt}\ {\isacharunderscore}{\kern0pt}\ {\isacharunderscore}{\kern0pt}\ {\isacharunderscore}{\kern0pt}\ {\isacharunderscore}{\kern0pt}\ {\isacharunderscore}{\kern0pt}\ {\isacharunderscore}{\kern0pt}\ {\isacharunderscore}{\kern0pt}\ {\isacharunderscore}{\kern0pt}\ {\isacharunderscore}{\kern0pt}{\isacharparenright}{\kern0pt}\ {\isasymRightarrow}\isanewline}%
\SNIP{definition:selectBrakeDisk------------------7}{%
\ \ \ \ \ \ \ \ \ \ f\ {\isacharparenleft}{\kern0pt}{\isasymlambda}\ {\isacharparenleft}{\kern0pt}x{\isacharcolon}{\kern0pt}{\isacharcolon}{\kern0pt}{\isacharprime}{\kern0pt}{\isasymalpha}{\isacharparenright}{\kern0pt}\ {\isacharparenleft}{\kern0pt}{\isacharunderscore}{\kern0pt}{\isacharcolon}{\kern0pt}{\isacharcolon}{\kern0pt}{\isacharprime}{\kern0pt}{\isasymbeta}{\isacharparenright}{\kern0pt}{\isachardot}{\kern0pt}\ {\isasymlfloor}{\isasymlfloor}x{\isasymrfloor}{\isasymrfloor}{\isacharparenright}{\kern0pt}\ mb{\isacharparenright}{\kern0pt}{\isachardoublequoteclose}}%
\SNIP{definition:selectBrakeDisk-----------0}{%
\setisabellecontext{Brake{\isacharunderscore}{\kern0pt}System}%
\isakeywordONE{definition}\isamarkupfalse%
\ select\isactrlsub B\isactrlsub r\isactrlsub a\isactrlsub k\isactrlsub e\isactrlsub D\isactrlsub i\isactrlsub s\isactrlsub k{\isasymO}{\isasymE}{\isasymM}{\isacharunderscore}{\kern0pt}{\isasymN}{\isasymU}{\isasymM}{\isasymB}{\isasymE}{\isasymR}\ {\isacharcolon}{\kern0pt}{\isacharcolon}{\kern0pt}\ {\isachardoublequoteopen}{\isacharparenleft}{\kern0pt}{\isacharparenleft}{\kern0pt}{\isacharprime}{\kern0pt}{\isasymalpha}\ {\isasymRightarrow}\ {\isacharprime}{\kern0pt}{\isasymbeta}\ {\isasymRightarrow}\ {\isasymlangle}{\isasymlangle}{\isacharprime}{\kern0pt}{\isasymalpha}{\isasymrangle}\isactrlsub {\isasymbottom}{\isasymrangle}\isactrlsub {\isasymbottom}{\isacharparenright}{\kern0pt}\ {\isasymRightarrow}\isanewline}%
\SNIP{definition:selectBrakeDisk-----------1}{%
\ \ \ \ \ \ \ \ \ \ \ \ \ \ \ \ \ \ \ \ \ \ \ \ \ \ \ \ \ \ \ \ \ \ \ \ \ \ \ \ \ \ \ \ \ \ \ \ int\ {\isasymRightarrow}\ {\isacharprime}{\kern0pt}a{\isacharcolon}{\kern0pt}{\isacharcolon}{\kern0pt}null{\isacharparenright}{\kern0pt}\ {\isasymRightarrow}\isanewline}%
\SNIP{definition:selectBrakeDisk-----------2}{%
\ \ \ \ \ \ \ \ \ \ \ \ \ \ \ \ \ \ \ \ \ \ \ \ \ \ \ \ \ \ \ \ \ \ \ \ \ \ \ \ \ \ \ \ \ \ {\isasymT}\isactrlsub B\isactrlsub r\isactrlsub a\isactrlsub k\isactrlsub e\isactrlsub D\isactrlsub i\isactrlsub s\isactrlsub k\ {\isasymRightarrow}\ {\isacharprime}{\kern0pt}a{\isachardoublequoteclose}\ \isakeywordTWO{where}\isanewline}%
\SNIP{definition:selectBrakeDisk-----------3}{%
\ \ {\isachardoublequoteopen}select\isactrlsub B\isactrlsub r\isactrlsub a\isactrlsub k\isactrlsub e\isactrlsub D\isactrlsub i\isactrlsub s\isactrlsub k{\isasymO}{\isasymE}{\isasymM}{\isacharunderscore}{\kern0pt}{\isasymN}{\isasymU}{\isasymM}{\isasymB}{\isasymE}{\isasymR}\ f\ {\isasymequiv}\ {\isacharparenleft}{\kern0pt}{\isasymlambda}\ X{\isacharcolon}{\kern0pt}{\isacharcolon}{\kern0pt}{\isasymT}\isactrlsub B\isactrlsub r\isactrlsub a\isactrlsub k\isactrlsub e\isactrlsub D\isactrlsub i\isactrlsub s\isactrlsub k{\isachardot}{\kern0pt}\isanewline}%
\SNIP{definition:selectBrakeDisk-----------4}{%
\ \ \ \ \ \ case\ X\ of\isanewline}%
\SNIP{definition:selectBrakeDisk-----------5}{%
\ \ \ \ \ \ \ \ {\isacharparenleft}{\kern0pt}mk\isactrlsub B\isactrlsub r\isactrlsub a\isactrlsub k\isactrlsub e\isactrlsub D\isactrlsub i\isactrlsub s\isactrlsub k\ {\isacharparenleft}{\kern0pt}{\isacharunderscore}{\kern0pt}{\isacharcolon}{\kern0pt}{\isacharcolon}{\kern0pt}oid{\isacharparenright}{\kern0pt}\ {\isacharunderscore}{\kern0pt}\ {\isasymbottom}\ {\isacharunderscore}{\kern0pt}\ {\isacharunderscore}{\kern0pt}\ {\isacharunderscore}{\kern0pt}\ {\isacharunderscore}{\kern0pt}\ {\isacharunderscore}{\kern0pt}\ {\isacharunderscore}{\kern0pt}\ {\isacharunderscore}{\kern0pt}\ {\isacharunderscore}{\kern0pt}\ {\isacharunderscore}{\kern0pt}\ {\isacharunderscore}{\kern0pt}{\isacharparenright}{\kern0pt}\ \ \ {\isasymRightarrow}\ null\ {\isacharbar}{\kern0pt}\isanewline}%
\SNIP{definition:selectBrakeDisk-----------6}{%
\ \ \ \ \ \ \ \ {\isacharparenleft}{\kern0pt}mk\isactrlsub B\isactrlsub r\isactrlsub a\isactrlsub k\isactrlsub e\isactrlsub D\isactrlsub i\isactrlsub s\isactrlsub k\ {\isacharparenleft}{\kern0pt}{\isacharunderscore}{\kern0pt}{\isacharcolon}{\kern0pt}{\isacharcolon}{\kern0pt}oid{\isacharparenright}{\kern0pt}\ {\isacharunderscore}{\kern0pt}\ {\isasymlfloor}mb{\isacharcolon}{\kern0pt}{\isacharcolon}{\kern0pt}int{\isasymrfloor}\ {\isacharunderscore}{\kern0pt}\ {\isacharunderscore}{\kern0pt}\ {\isacharunderscore}{\kern0pt}\ {\isacharunderscore}{\kern0pt}\ {\isacharunderscore}{\kern0pt}\ {\isacharunderscore}{\kern0pt}\ {\isacharunderscore}{\kern0pt}\ {\isacharunderscore}{\kern0pt}\ {\isacharunderscore}{\kern0pt}\ {\isacharunderscore}{\kern0pt}{\isacharparenright}{\kern0pt}\ {\isasymRightarrow}\isanewline}%
\SNIP{definition:selectBrakeDisk-----------7}{%
\ \ \ \ \ \ \ \ \ \ f\ {\isacharparenleft}{\kern0pt}{\isasymlambda}\ {\isacharparenleft}{\kern0pt}x{\isacharcolon}{\kern0pt}{\isacharcolon}{\kern0pt}{\isacharprime}{\kern0pt}{\isasymalpha}{\isacharparenright}{\kern0pt}\ {\isacharparenleft}{\kern0pt}{\isacharunderscore}{\kern0pt}{\isacharcolon}{\kern0pt}{\isacharcolon}{\kern0pt}{\isacharprime}{\kern0pt}{\isasymbeta}{\isacharparenright}{\kern0pt}{\isachardot}{\kern0pt}\ {\isasymlfloor}{\isasymlfloor}x{\isasymrfloor}{\isasymrfloor}{\isacharparenright}{\kern0pt}\ mb{\isacharparenright}{\kern0pt}{\isachardoublequoteclose}}%
\SNIP{definition:selectBrakeDisk----------------0}{%
\setisabellecontext{Brake{\isacharunderscore}{\kern0pt}System}%
\isakeywordONE{definition}\isamarkupfalse%
\ select\isactrlsub B\isactrlsub r\isactrlsub a\isactrlsub k\isactrlsub e\isactrlsub D\isactrlsub i\isactrlsub s\isactrlsub k{\isasymF}{\isasymI}{\isasymT}{\isasymT}{\isasymI}{\isasymN}{\isasymG}{\isasymP}{\isasymO}{\isasymS}{\isasymI}{\isasymT}{\isasymI}{\isasymO}{\isasymN}\ {\isacharcolon}{\kern0pt}{\isacharcolon}{\kern0pt}\ {\isachardoublequoteopen}{\isacharparenleft}{\kern0pt}{\isacharparenleft}{\kern0pt}{\isacharprime}{\kern0pt}{\isasymalpha}\ {\isasymRightarrow}\ {\isacharprime}{\kern0pt}{\isasymbeta}\ {\isasymRightarrow}\ {\isasymlangle}{\isasymlangle}{\isacharprime}{\kern0pt}{\isasymalpha}{\isasymrangle}\isactrlsub {\isasymbottom}{\isasymrangle}\isactrlsub {\isasymbottom}{\isacharparenright}{\kern0pt}\ {\isasymRightarrow}\isanewline}%
\SNIP{definition:selectBrakeDisk----------------1}{%
\ \ \ \ \ \ \ \ \ \ \ \ \ \ \ \ \ \ \ \ \ \ \ \ \ \ \ \ \ \ \ \ \ \ \ \ \ \ \ \ \ \ \ \ \ \ \ \ \ \ \ \ string\ {\isasymRightarrow}\ {\isacharprime}{\kern0pt}a{\isacharcolon}{\kern0pt}{\isacharcolon}{\kern0pt}null{\isacharparenright}{\kern0pt}\ {\isasymRightarrow}\isanewline}%
\SNIP{definition:selectBrakeDisk----------------2}{%
\ \ \ \ \ \ \ \ \ \ \ \ \ \ \ \ \ \ \ \ \ \ \ \ \ \ \ \ \ \ \ \ \ \ \ \ \ \ \ \ \ \ \ \ \ \ \ \ \ \ {\isasymT}\isactrlsub B\isactrlsub r\isactrlsub a\isactrlsub k\isactrlsub e\isactrlsub D\isactrlsub i\isactrlsub s\isactrlsub k\ {\isasymRightarrow}\ {\isacharprime}{\kern0pt}a{\isachardoublequoteclose}\ \isakeywordTWO{where}\isanewline}%
\SNIP{definition:selectBrakeDisk----------------3}{%
\ \ {\isachardoublequoteopen}select\isactrlsub B\isactrlsub r\isactrlsub a\isactrlsub k\isactrlsub e\isactrlsub D\isactrlsub i\isactrlsub s\isactrlsub k{\isasymF}{\isasymI}{\isasymT}{\isasymT}{\isasymI}{\isasymN}{\isasymG}{\isasymP}{\isasymO}{\isasymS}{\isasymI}{\isasymT}{\isasymI}{\isasymO}{\isasymN}\ f\ {\isasymequiv}\ {\isacharparenleft}{\kern0pt}{\isasymlambda}\ X{\isacharcolon}{\kern0pt}{\isacharcolon}{\kern0pt}{\isasymT}\isactrlsub B\isactrlsub r\isactrlsub a\isactrlsub k\isactrlsub e\isactrlsub D\isactrlsub i\isactrlsub s\isactrlsub k{\isachardot}{\kern0pt}\isanewline}%
\SNIP{definition:selectBrakeDisk----------------4}{%
\ \ \ \ \ \ case\ X\ of\isanewline}%
\SNIP{definition:selectBrakeDisk----------------5}{%
\ \ \ \ \ \ \ \ {\isacharparenleft}{\kern0pt}mk\isactrlsub B\isactrlsub r\isactrlsub a\isactrlsub k\isactrlsub e\isactrlsub D\isactrlsub i\isactrlsub s\isactrlsub k\ {\isacharparenleft}{\kern0pt}{\isacharunderscore}{\kern0pt}{\isacharcolon}{\kern0pt}{\isacharcolon}{\kern0pt}oid{\isacharparenright}{\kern0pt}\ {\isacharunderscore}{\kern0pt}\ {\isacharunderscore}{\kern0pt}\ {\isasymbottom}\ {\isacharunderscore}{\kern0pt}\ {\isacharunderscore}{\kern0pt}\ {\isacharunderscore}{\kern0pt}\ {\isacharunderscore}{\kern0pt}\ {\isacharunderscore}{\kern0pt}\ {\isacharunderscore}{\kern0pt}\ {\isacharunderscore}{\kern0pt}\ {\isacharunderscore}{\kern0pt}\ {\isacharunderscore}{\kern0pt}{\isacharparenright}{\kern0pt}\ \ \ {\isasymRightarrow}\ null\ {\isacharbar}{\kern0pt}\isanewline}%
\SNIP{definition:selectBrakeDisk----------------6}{%
\ \ \ \ \ \ \ \ {\isacharparenleft}{\kern0pt}mk\isactrlsub B\isactrlsub r\isactrlsub a\isactrlsub k\isactrlsub e\isactrlsub D\isactrlsub i\isactrlsub s\isactrlsub k\ {\isacharparenleft}{\kern0pt}{\isacharunderscore}{\kern0pt}{\isacharcolon}{\kern0pt}{\isacharcolon}{\kern0pt}oid{\isacharparenright}{\kern0pt}\ {\isacharunderscore}{\kern0pt}\ {\isacharunderscore}{\kern0pt}\ {\isasymlfloor}mb{\isacharcolon}{\kern0pt}{\isacharcolon}{\kern0pt}string{\isasymrfloor}\ {\isacharunderscore}{\kern0pt}\ {\isacharunderscore}{\kern0pt}\ {\isacharunderscore}{\kern0pt}\ {\isacharunderscore}{\kern0pt}\ {\isacharunderscore}{\kern0pt}\ {\isacharunderscore}{\kern0pt}\ {\isacharunderscore}{\kern0pt}\ {\isacharunderscore}{\kern0pt}\ {\isacharunderscore}{\kern0pt}{\isacharparenright}{\kern0pt}\ {\isasymRightarrow}\isanewline}%
\SNIP{definition:selectBrakeDisk----------------7}{%
\ \ \ \ \ \ \ \ \ \ f\ {\isacharparenleft}{\kern0pt}{\isasymlambda}\ {\isacharparenleft}{\kern0pt}x{\isacharcolon}{\kern0pt}{\isacharcolon}{\kern0pt}{\isacharprime}{\kern0pt}{\isasymalpha}{\isacharparenright}{\kern0pt}\ {\isacharparenleft}{\kern0pt}{\isacharunderscore}{\kern0pt}{\isacharcolon}{\kern0pt}{\isacharcolon}{\kern0pt}{\isacharprime}{\kern0pt}{\isasymbeta}{\isacharparenright}{\kern0pt}{\isachardot}{\kern0pt}\ {\isasymlfloor}{\isasymlfloor}x{\isasymrfloor}{\isasymrfloor}{\isacharparenright}{\kern0pt}\ mb{\isacharparenright}{\kern0pt}{\isachardoublequoteclose}}%
\SNIP{definition:selectBrakeDisk---0}{%
\setisabellecontext{Brake{\isacharunderscore}{\kern0pt}System}%
\isakeywordONE{definition}\isamarkupfalse%
\ select\isactrlsub B\isactrlsub r\isactrlsub a\isactrlsub k\isactrlsub e\isactrlsub D\isactrlsub i\isactrlsub s\isactrlsub k{\isasymI}{\isasymD}\ {\isacharcolon}{\kern0pt}{\isacharcolon}{\kern0pt}\ {\isachardoublequoteopen}{\isacharparenleft}{\kern0pt}{\isacharparenleft}{\kern0pt}{\isacharprime}{\kern0pt}{\isasymalpha}\ {\isasymRightarrow}\ {\isacharprime}{\kern0pt}{\isasymbeta}\ {\isasymRightarrow}\ {\isasymlangle}{\isasymlangle}{\isacharprime}{\kern0pt}{\isasymalpha}{\isasymrangle}\isactrlsub {\isasymbottom}{\isasymrangle}\isactrlsub {\isasymbottom}{\isacharparenright}{\kern0pt}\ {\isasymRightarrow}\ string\ {\isasymRightarrow}\ {\isacharprime}{\kern0pt}a{\isacharcolon}{\kern0pt}{\isacharcolon}{\kern0pt}null{\isacharparenright}{\kern0pt}\ {\isasymRightarrow}\isanewline}%
\SNIP{definition:selectBrakeDisk---1}{%
\ \ \ \ \ \ \ \ \ \ \ \ \ \ \ \ \ \ \ \ \ \ \ \ \ \ \ \ \ \ \ \ \ \ {\isasymT}\isactrlsub B\isactrlsub r\isactrlsub a\isactrlsub k\isactrlsub e\isactrlsub D\isactrlsub i\isactrlsub s\isactrlsub k\ {\isasymRightarrow}\ {\isacharprime}{\kern0pt}a{\isachardoublequoteclose}\ \isakeywordTWO{where}\isanewline}%
\SNIP{definition:selectBrakeDisk---2}{%
\ \ {\isachardoublequoteopen}select\isactrlsub B\isactrlsub r\isactrlsub a\isactrlsub k\isactrlsub e\isactrlsub D\isactrlsub i\isactrlsub s\isactrlsub k{\isasymI}{\isasymD}\ f\ {\isasymequiv}\ {\isacharparenleft}{\kern0pt}{\isasymlambda}\ X{\isacharcolon}{\kern0pt}{\isacharcolon}{\kern0pt}{\isasymT}\isactrlsub B\isactrlsub r\isactrlsub a\isactrlsub k\isactrlsub e\isactrlsub D\isactrlsub i\isactrlsub s\isactrlsub k{\isachardot}{\kern0pt}\isanewline}%
\SNIP{definition:selectBrakeDisk---3}{%
\ \ \ \ \ \ case\ X\ of\isanewline}%
\SNIP{definition:selectBrakeDisk---4}{%
\ \ \ \ \ \ \ \ {\isacharparenleft}{\kern0pt}mk\isactrlsub B\isactrlsub r\isactrlsub a\isactrlsub k\isactrlsub e\isactrlsub D\isactrlsub i\isactrlsub s\isactrlsub k\ {\isacharparenleft}{\kern0pt}{\isacharunderscore}{\kern0pt}{\isacharcolon}{\kern0pt}{\isacharcolon}{\kern0pt}oid{\isacharparenright}{\kern0pt}\ {\isacharunderscore}{\kern0pt}\ {\isacharunderscore}{\kern0pt}\ {\isacharunderscore}{\kern0pt}\ {\isasymbottom}\ {\isacharunderscore}{\kern0pt}\ {\isacharunderscore}{\kern0pt}\ {\isacharunderscore}{\kern0pt}\ {\isacharunderscore}{\kern0pt}\ {\isacharunderscore}{\kern0pt}\ {\isacharunderscore}{\kern0pt}\ {\isacharunderscore}{\kern0pt}\ {\isacharunderscore}{\kern0pt}{\isacharparenright}{\kern0pt}\ \ \ {\isasymRightarrow}\ null\ {\isacharbar}{\kern0pt}\isanewline}%
\SNIP{definition:selectBrakeDisk---5}{%
\ \ \ \ \ \ \ \ {\isacharparenleft}{\kern0pt}mk\isactrlsub B\isactrlsub r\isactrlsub a\isactrlsub k\isactrlsub e\isactrlsub D\isactrlsub i\isactrlsub s\isactrlsub k\ {\isacharparenleft}{\kern0pt}{\isacharunderscore}{\kern0pt}{\isacharcolon}{\kern0pt}{\isacharcolon}{\kern0pt}oid{\isacharparenright}{\kern0pt}\ {\isacharunderscore}{\kern0pt}\ {\isacharunderscore}{\kern0pt}\ {\isacharunderscore}{\kern0pt}\ {\isasymlfloor}mb{\isacharcolon}{\kern0pt}{\isacharcolon}{\kern0pt}string{\isasymrfloor}\ {\isacharunderscore}{\kern0pt}\ {\isacharunderscore}{\kern0pt}\ {\isacharunderscore}{\kern0pt}\ {\isacharunderscore}{\kern0pt}\ {\isacharunderscore}{\kern0pt}\ {\isacharunderscore}{\kern0pt}\ {\isacharunderscore}{\kern0pt}\ {\isacharunderscore}{\kern0pt}{\isacharparenright}{\kern0pt}\ {\isasymRightarrow}\isanewline}%
\SNIP{definition:selectBrakeDisk---6}{%
\ \ \ \ \ \ \ \ \ \ f\ {\isacharparenleft}{\kern0pt}{\isasymlambda}\ {\isacharparenleft}{\kern0pt}x{\isacharcolon}{\kern0pt}{\isacharcolon}{\kern0pt}{\isacharprime}{\kern0pt}{\isasymalpha}{\isacharparenright}{\kern0pt}\ {\isacharparenleft}{\kern0pt}{\isacharunderscore}{\kern0pt}{\isacharcolon}{\kern0pt}{\isacharcolon}{\kern0pt}{\isacharprime}{\kern0pt}{\isasymbeta}{\isacharparenright}{\kern0pt}{\isachardot}{\kern0pt}\ {\isasymlfloor}{\isasymlfloor}x{\isasymrfloor}{\isasymrfloor}{\isacharparenright}{\kern0pt}\ mb{\isacharparenright}{\kern0pt}{\isachardoublequoteclose}}%
\SNIP{definition:selectBrakeDisk-------------0}{%
\setisabellecontext{Brake{\isacharunderscore}{\kern0pt}System}%
\isakeywordONE{definition}\isamarkupfalse%
\ select\isactrlsub B\isactrlsub r\isactrlsub a\isactrlsub k\isactrlsub e\isactrlsub D\isactrlsub i\isactrlsub s\isactrlsub k{\isasymD}{\isasymI}{\isasymA}{\isasymM}{\isasymE}{\isasymT}{\isasymE}{\isasymR}{\isasymI}{\isasymN}{\isasymM}{\isasymM}\ {\isacharcolon}{\kern0pt}{\isacharcolon}{\kern0pt}\ {\isachardoublequoteopen}{\isacharparenleft}{\kern0pt}{\isacharparenleft}{\kern0pt}{\isacharprime}{\kern0pt}{\isasymalpha}\ {\isasymRightarrow}\ {\isacharprime}{\kern0pt}{\isasymbeta}\ {\isasymRightarrow}\ {\isasymlangle}{\isasymlangle}{\isacharprime}{\kern0pt}{\isasymalpha}{\isasymrangle}\isactrlsub {\isasymbottom}{\isasymrangle}\isactrlsub {\isasymbottom}{\isacharparenright}{\kern0pt}\ {\isasymRightarrow}\isanewline}%
\SNIP{definition:selectBrakeDisk-------------1}{%
\ \ \ \ \ \ \ \ \ \ \ \ \ \ \ \ \ \ \ \ \ \ \ \ \ \ \ \ \ \ \ \ \ \ \ \ \ \ \ \ \ \ \ \ \ \ \ \ \ \ \ \ int\ {\isasymRightarrow}\ {\isacharprime}{\kern0pt}a{\isacharcolon}{\kern0pt}{\isacharcolon}{\kern0pt}null{\isacharparenright}{\kern0pt}\ {\isasymRightarrow}\isanewline}%
\SNIP{definition:selectBrakeDisk-------------2}{%
\ \ \ \ \ \ \ \ \ \ \ \ \ \ \ \ \ \ \ \ \ \ \ \ \ \ \ \ \ \ \ \ \ \ \ \ \ \ \ \ \ \ \ \ \ \ \ \ \ \ {\isasymT}\isactrlsub B\isactrlsub r\isactrlsub a\isactrlsub k\isactrlsub e\isactrlsub D\isactrlsub i\isactrlsub s\isactrlsub k\ {\isasymRightarrow}\ {\isacharprime}{\kern0pt}a{\isachardoublequoteclose}\ \isakeywordTWO{where}\isanewline}%
\SNIP{definition:selectBrakeDisk-------------3}{%
\ \ {\isachardoublequoteopen}select\isactrlsub B\isactrlsub r\isactrlsub a\isactrlsub k\isactrlsub e\isactrlsub D\isactrlsub i\isactrlsub s\isactrlsub k{\isasymD}{\isasymI}{\isasymA}{\isasymM}{\isasymE}{\isasymT}{\isasymE}{\isasymR}{\isasymI}{\isasymN}{\isasymM}{\isasymM}\ f\ {\isasymequiv}\ {\isacharparenleft}{\kern0pt}{\isasymlambda}\ X{\isacharcolon}{\kern0pt}{\isacharcolon}{\kern0pt}{\isasymT}\isactrlsub B\isactrlsub r\isactrlsub a\isactrlsub k\isactrlsub e\isactrlsub D\isactrlsub i\isactrlsub s\isactrlsub k{\isachardot}{\kern0pt}\isanewline}%
\SNIP{definition:selectBrakeDisk-------------4}{%
\ \ \ \ \ \ case\ X\ of\isanewline}%
\SNIP{definition:selectBrakeDisk-------------5}{%
\ \ \ \ \ \ \ \ {\isacharparenleft}{\kern0pt}mk\isactrlsub B\isactrlsub r\isactrlsub a\isactrlsub k\isactrlsub e\isactrlsub D\isactrlsub i\isactrlsub s\isactrlsub k\ {\isacharparenleft}{\kern0pt}{\isacharunderscore}{\kern0pt}{\isacharcolon}{\kern0pt}{\isacharcolon}{\kern0pt}oid{\isacharparenright}{\kern0pt}\ {\isacharunderscore}{\kern0pt}\ {\isacharunderscore}{\kern0pt}\ {\isacharunderscore}{\kern0pt}\ {\isacharunderscore}{\kern0pt}\ {\isasymbottom}\ {\isacharunderscore}{\kern0pt}\ {\isacharunderscore}{\kern0pt}\ {\isacharunderscore}{\kern0pt}\ {\isacharunderscore}{\kern0pt}\ {\isacharunderscore}{\kern0pt}\ {\isacharunderscore}{\kern0pt}\ {\isacharunderscore}{\kern0pt}{\isacharparenright}{\kern0pt}\ \ \ {\isasymRightarrow}\ null\ {\isacharbar}{\kern0pt}\isanewline}%
\SNIP{definition:selectBrakeDisk-------------6}{%
\ \ \ \ \ \ \ \ {\isacharparenleft}{\kern0pt}mk\isactrlsub B\isactrlsub r\isactrlsub a\isactrlsub k\isactrlsub e\isactrlsub D\isactrlsub i\isactrlsub s\isactrlsub k\ {\isacharparenleft}{\kern0pt}{\isacharunderscore}{\kern0pt}{\isacharcolon}{\kern0pt}{\isacharcolon}{\kern0pt}oid{\isacharparenright}{\kern0pt}\ {\isacharunderscore}{\kern0pt}\ {\isacharunderscore}{\kern0pt}\ {\isacharunderscore}{\kern0pt}\ {\isacharunderscore}{\kern0pt}\ {\isasymlfloor}mb{\isacharcolon}{\kern0pt}{\isacharcolon}{\kern0pt}int{\isasymrfloor}\ {\isacharunderscore}{\kern0pt}\ {\isacharunderscore}{\kern0pt}\ {\isacharunderscore}{\kern0pt}\ {\isacharunderscore}{\kern0pt}\ {\isacharunderscore}{\kern0pt}\ {\isacharunderscore}{\kern0pt}\ {\isacharunderscore}{\kern0pt}{\isacharparenright}{\kern0pt}\ {\isasymRightarrow}\isanewline}%
\SNIP{definition:selectBrakeDisk-------------7}{%
\ \ \ \ \ \ \ \ \ \ f\ {\isacharparenleft}{\kern0pt}{\isasymlambda}\ {\isacharparenleft}{\kern0pt}x{\isacharcolon}{\kern0pt}{\isacharcolon}{\kern0pt}{\isacharprime}{\kern0pt}{\isasymalpha}{\isacharparenright}{\kern0pt}\ {\isacharparenleft}{\kern0pt}{\isacharunderscore}{\kern0pt}{\isacharcolon}{\kern0pt}{\isacharcolon}{\kern0pt}{\isacharprime}{\kern0pt}{\isasymbeta}{\isacharparenright}{\kern0pt}{\isachardot}{\kern0pt}\ {\isasymlfloor}{\isasymlfloor}x{\isasymrfloor}{\isasymrfloor}{\isacharparenright}{\kern0pt}\ mb{\isacharparenright}{\kern0pt}{\isachardoublequoteclose}}%
\SNIP{definition:selectBrakeDisk----------------------0}{%
\setisabellecontext{Brake{\isacharunderscore}{\kern0pt}System}%
\isakeywordONE{definition}\isamarkupfalse%
\ select\isactrlsub B\isactrlsub r\isactrlsub a\isactrlsub k\isactrlsub e\isactrlsub D\isactrlsub i\isactrlsub s\isactrlsub k{\isasymC}{\isasymE}{\isasymN}{\isasymT}{\isasymE}{\isasymR}{\isasymI}{\isasymN}{\isasymG}{\isasymD}{\isasymI}{\isasymA}{\isasymM}{\isasymE}{\isasymT}{\isasymE}{\isasymR}{\isasymI}{\isasymN}{\isasymM}{\isasymM}\ {\isacharcolon}{\kern0pt}{\isacharcolon}{\kern0pt}\ {\isachardoublequoteopen}{\isacharparenleft}{\kern0pt}{\isacharparenleft}{\kern0pt}{\isacharprime}{\kern0pt}{\isasymalpha}\ {\isasymRightarrow}\ {\isacharprime}{\kern0pt}{\isasymbeta}\ {\isasymRightarrow}\isanewline}%
\SNIP{definition:selectBrakeDisk----------------------1}{%
\ \ \ \ \ \ \ \ \ \ \ \ \ \ \ \ \ \ \ \ \ \ \ \ \ \ \ \ \ \ \ \ \ \ \ \ \ \ \ \ \ \ \ \ \ \ \ \ \ \ \ \ \ \ \ \ \ \ \ \ \ \ \ \ {\isasymlangle}{\isasymlangle}{\isacharprime}{\kern0pt}{\isasymalpha}{\isasymrangle}\isactrlsub {\isasymbottom}{\isasymrangle}\isactrlsub {\isasymbottom}{\isacharparenright}{\kern0pt}\ {\isasymRightarrow}\isanewline}%
\SNIP{definition:selectBrakeDisk----------------------2}{%
\ \ \ \ \ \ \ \ \ \ \ \ \ \ \ \ \ \ \ \ \ \ \ \ \ \ \ \ \ \ \ \ \ \ \ \ \ \ \ \ \ \ \ \ \ \ \ \ \ \ \ \ \ \ \ \ \ \ \ \ \ \ int\ {\isasymRightarrow}\ {\isacharprime}{\kern0pt}a{\isacharcolon}{\kern0pt}{\isacharcolon}{\kern0pt}null{\isacharparenright}{\kern0pt}\ {\isasymRightarrow}\isanewline}%
\SNIP{definition:selectBrakeDisk----------------------3}{%
\ \ \ \ \ \ \ \ \ \ \ \ \ \ \ \ \ \ \ \ \ \ \ \ \ \ \ \ \ \ \ \ \ \ \ \ \ \ \ \ \ \ \ \ \ \ \ \ \ \ \ \ \ \ \ \ \ \ \ \ {\isasymT}\isactrlsub B\isactrlsub r\isactrlsub a\isactrlsub k\isactrlsub e\isactrlsub D\isactrlsub i\isactrlsub s\isactrlsub k\ {\isasymRightarrow}\ {\isacharprime}{\kern0pt}a{\isachardoublequoteclose}\ \isakeywordTWO{where}\isanewline}%
\SNIP{definition:selectBrakeDisk----------------------4}{%
\ \ {\isachardoublequoteopen}select\isactrlsub B\isactrlsub r\isactrlsub a\isactrlsub k\isactrlsub e\isactrlsub D\isactrlsub i\isactrlsub s\isactrlsub k{\isasymC}{\isasymE}{\isasymN}{\isasymT}{\isasymE}{\isasymR}{\isasymI}{\isasymN}{\isasymG}{\isasymD}{\isasymI}{\isasymA}{\isasymM}{\isasymE}{\isasymT}{\isasymE}{\isasymR}{\isasymI}{\isasymN}{\isasymM}{\isasymM}\ f\ {\isasymequiv}\ {\isacharparenleft}{\kern0pt}{\isasymlambda}\ X{\isacharcolon}{\kern0pt}{\isacharcolon}{\kern0pt}{\isasymT}\isactrlsub B\isactrlsub r\isactrlsub a\isactrlsub k\isactrlsub e\isactrlsub D\isactrlsub i\isactrlsub s\isactrlsub k{\isachardot}{\kern0pt}\isanewline}%
\SNIP{definition:selectBrakeDisk----------------------5}{%
\ \ \ \ \ \ case\ X\ of\isanewline}%
\SNIP{definition:selectBrakeDisk----------------------6}{%
\ \ \ \ \ \ \ \ {\isacharparenleft}{\kern0pt}mk\isactrlsub B\isactrlsub r\isactrlsub a\isactrlsub k\isactrlsub e\isactrlsub D\isactrlsub i\isactrlsub s\isactrlsub k\ {\isacharparenleft}{\kern0pt}{\isacharunderscore}{\kern0pt}{\isacharcolon}{\kern0pt}{\isacharcolon}{\kern0pt}oid{\isacharparenright}{\kern0pt}\ {\isacharunderscore}{\kern0pt}\ {\isacharunderscore}{\kern0pt}\ {\isacharunderscore}{\kern0pt}\ {\isacharunderscore}{\kern0pt}\ {\isacharunderscore}{\kern0pt}\ {\isasymbottom}\ {\isacharunderscore}{\kern0pt}\ {\isacharunderscore}{\kern0pt}\ {\isacharunderscore}{\kern0pt}\ {\isacharunderscore}{\kern0pt}\ {\isacharunderscore}{\kern0pt}\ {\isacharunderscore}{\kern0pt}{\isacharparenright}{\kern0pt}\ \ \ {\isasymRightarrow}\ null\ {\isacharbar}{\kern0pt}\isanewline}%
\SNIP{definition:selectBrakeDisk----------------------7}{%
\ \ \ \ \ \ \ \ {\isacharparenleft}{\kern0pt}mk\isactrlsub B\isactrlsub r\isactrlsub a\isactrlsub k\isactrlsub e\isactrlsub D\isactrlsub i\isactrlsub s\isactrlsub k\ {\isacharparenleft}{\kern0pt}{\isacharunderscore}{\kern0pt}{\isacharcolon}{\kern0pt}{\isacharcolon}{\kern0pt}oid{\isacharparenright}{\kern0pt}\ {\isacharunderscore}{\kern0pt}\ {\isacharunderscore}{\kern0pt}\ {\isacharunderscore}{\kern0pt}\ {\isacharunderscore}{\kern0pt}\ {\isacharunderscore}{\kern0pt}\ {\isasymlfloor}mb{\isacharcolon}{\kern0pt}{\isacharcolon}{\kern0pt}int{\isasymrfloor}\ {\isacharunderscore}{\kern0pt}\ {\isacharunderscore}{\kern0pt}\ {\isacharunderscore}{\kern0pt}\ {\isacharunderscore}{\kern0pt}\ {\isacharunderscore}{\kern0pt}\ {\isacharunderscore}{\kern0pt}{\isacharparenright}{\kern0pt}\ {\isasymRightarrow}\isanewline}%
\SNIP{definition:selectBrakeDisk----------------------8}{%
\ \ \ \ \ \ \ \ \ \ f\ {\isacharparenleft}{\kern0pt}{\isasymlambda}\ {\isacharparenleft}{\kern0pt}x{\isacharcolon}{\kern0pt}{\isacharcolon}{\kern0pt}{\isacharprime}{\kern0pt}{\isasymalpha}{\isacharparenright}{\kern0pt}\ {\isacharparenleft}{\kern0pt}{\isacharunderscore}{\kern0pt}{\isacharcolon}{\kern0pt}{\isacharcolon}{\kern0pt}{\isacharprime}{\kern0pt}{\isasymbeta}{\isacharparenright}{\kern0pt}{\isachardot}{\kern0pt}\ {\isasymlfloor}{\isasymlfloor}x{\isasymrfloor}{\isasymrfloor}{\isacharparenright}{\kern0pt}\ mb{\isacharparenright}{\kern0pt}{\isachardoublequoteclose}}%
\SNIP{definition:selectBrakeDisk--------------0}{%
\setisabellecontext{Brake{\isacharunderscore}{\kern0pt}System}%
\isakeywordONE{definition}\isamarkupfalse%
\ select\isactrlsub B\isactrlsub r\isactrlsub a\isactrlsub k\isactrlsub e\isactrlsub D\isactrlsub i\isactrlsub s\isactrlsub k{\isasymR}{\isasymI}{\isasymM}{\isasymH}{\isasymO}{\isasymL}{\isasymE}{\isasymN}{\isasymU}{\isasymM}{\isasymB}{\isasymE}{\isasymR}\ {\isacharcolon}{\kern0pt}{\isacharcolon}{\kern0pt}\ {\isachardoublequoteopen}{\isacharparenleft}{\kern0pt}{\isacharparenleft}{\kern0pt}{\isacharprime}{\kern0pt}{\isasymalpha}\ {\isasymRightarrow}\ {\isacharprime}{\kern0pt}{\isasymbeta}\ {\isasymRightarrow}\ {\isasymlangle}{\isasymlangle}{\isacharprime}{\kern0pt}{\isasymalpha}{\isasymrangle}\isactrlsub {\isasymbottom}{\isasymrangle}\isactrlsub {\isasymbottom}{\isacharparenright}{\kern0pt}\ {\isasymRightarrow}\isanewline}%
\SNIP{definition:selectBrakeDisk--------------1}{%
\ \ \ \ \ \ \ \ \ \ \ \ \ \ \ \ \ \ \ \ \ \ \ \ \ \ \ \ \ \ \ \ \ \ \ \ \ \ \ \ \ \ \ \ \ \ \ \ \ \ \ \ \ \ int\ {\isasymRightarrow}\ {\isacharprime}{\kern0pt}a{\isacharcolon}{\kern0pt}{\isacharcolon}{\kern0pt}null{\isacharparenright}{\kern0pt}\ {\isasymRightarrow}\isanewline}%
\SNIP{definition:selectBrakeDisk--------------2}{%
\ \ \ \ \ \ \ \ \ \ \ \ \ \ \ \ \ \ \ \ \ \ \ \ \ \ \ \ \ \ \ \ \ \ \ \ \ \ \ \ \ \ \ \ \ \ \ \ \ \ \ \ {\isasymT}\isactrlsub B\isactrlsub r\isactrlsub a\isactrlsub k\isactrlsub e\isactrlsub D\isactrlsub i\isactrlsub s\isactrlsub k\ {\isasymRightarrow}\ {\isacharprime}{\kern0pt}a{\isachardoublequoteclose}\ \isakeywordTWO{where}\isanewline}%
\SNIP{definition:selectBrakeDisk--------------3}{%
\ \ {\isachardoublequoteopen}select\isactrlsub B\isactrlsub r\isactrlsub a\isactrlsub k\isactrlsub e\isactrlsub D\isactrlsub i\isactrlsub s\isactrlsub k{\isasymR}{\isasymI}{\isasymM}{\isasymH}{\isasymO}{\isasymL}{\isasymE}{\isasymN}{\isasymU}{\isasymM}{\isasymB}{\isasymE}{\isasymR}\ f\ {\isasymequiv}\ {\isacharparenleft}{\kern0pt}{\isasymlambda}\ X{\isacharcolon}{\kern0pt}{\isacharcolon}{\kern0pt}{\isasymT}\isactrlsub B\isactrlsub r\isactrlsub a\isactrlsub k\isactrlsub e\isactrlsub D\isactrlsub i\isactrlsub s\isactrlsub k{\isachardot}{\kern0pt}\isanewline}%
\SNIP{definition:selectBrakeDisk--------------4}{%
\ \ \ \ \ \ case\ X\ of\isanewline}%
\SNIP{definition:selectBrakeDisk--------------5}{%
\ \ \ \ \ \ \ \ {\isacharparenleft}{\kern0pt}mk\isactrlsub B\isactrlsub r\isactrlsub a\isactrlsub k\isactrlsub e\isactrlsub D\isactrlsub i\isactrlsub s\isactrlsub k\ {\isacharparenleft}{\kern0pt}{\isacharunderscore}{\kern0pt}{\isacharcolon}{\kern0pt}{\isacharcolon}{\kern0pt}oid{\isacharparenright}{\kern0pt}\ {\isacharunderscore}{\kern0pt}\ {\isacharunderscore}{\kern0pt}\ {\isacharunderscore}{\kern0pt}\ {\isacharunderscore}{\kern0pt}\ {\isacharunderscore}{\kern0pt}\ {\isacharunderscore}{\kern0pt}\ {\isasymbottom}\ {\isacharunderscore}{\kern0pt}\ {\isacharunderscore}{\kern0pt}\ {\isacharunderscore}{\kern0pt}\ {\isacharunderscore}{\kern0pt}\ {\isacharunderscore}{\kern0pt}{\isacharparenright}{\kern0pt}\ \ \ {\isasymRightarrow}\ null\ {\isacharbar}{\kern0pt}\isanewline}%
\SNIP{definition:selectBrakeDisk--------------6}{%
\ \ \ \ \ \ \ \ {\isacharparenleft}{\kern0pt}mk\isactrlsub B\isactrlsub r\isactrlsub a\isactrlsub k\isactrlsub e\isactrlsub D\isactrlsub i\isactrlsub s\isactrlsub k\ {\isacharparenleft}{\kern0pt}{\isacharunderscore}{\kern0pt}{\isacharcolon}{\kern0pt}{\isacharcolon}{\kern0pt}oid{\isacharparenright}{\kern0pt}\ {\isacharunderscore}{\kern0pt}\ {\isacharunderscore}{\kern0pt}\ {\isacharunderscore}{\kern0pt}\ {\isacharunderscore}{\kern0pt}\ {\isacharunderscore}{\kern0pt}\ {\isacharunderscore}{\kern0pt}\ {\isasymlfloor}mb{\isacharcolon}{\kern0pt}{\isacharcolon}{\kern0pt}int{\isasymrfloor}\ {\isacharunderscore}{\kern0pt}\ {\isacharunderscore}{\kern0pt}\ {\isacharunderscore}{\kern0pt}\ {\isacharunderscore}{\kern0pt}\ {\isacharunderscore}{\kern0pt}{\isacharparenright}{\kern0pt}\ {\isasymRightarrow}\isanewline}%
\SNIP{definition:selectBrakeDisk--------------7}{%
\ \ \ \ \ \ \ \ \ \ f\ {\isacharparenleft}{\kern0pt}{\isasymlambda}\ {\isacharparenleft}{\kern0pt}x{\isacharcolon}{\kern0pt}{\isacharcolon}{\kern0pt}{\isacharprime}{\kern0pt}{\isasymalpha}{\isacharparenright}{\kern0pt}\ {\isacharparenleft}{\kern0pt}{\isacharunderscore}{\kern0pt}{\isacharcolon}{\kern0pt}{\isacharcolon}{\kern0pt}{\isacharprime}{\kern0pt}{\isasymbeta}{\isacharparenright}{\kern0pt}{\isachardot}{\kern0pt}\ {\isasymlfloor}{\isasymlfloor}x{\isasymrfloor}{\isasymrfloor}{\isacharparenright}{\kern0pt}\ mb{\isacharparenright}{\kern0pt}{\isachardoublequoteclose}}%
\SNIP{definition:selectBrakeDisk----------------------0}{%
\setisabellecontext{Brake{\isacharunderscore}{\kern0pt}System}%
\isakeywordONE{definition}\isamarkupfalse%
\ select\isactrlsub B\isactrlsub r\isactrlsub a\isactrlsub k\isactrlsub e\isactrlsub D\isactrlsub i\isactrlsub s\isactrlsub k{\isasymH}{\isasymO}{\isasymL}{\isasymE}{\isasymA}{\isasymR}{\isasymR}{\isasymA}{\isasymN}{\isasymG}{\isasymE}{\isasymM}{\isasymE}{\isasymN}{\isasymT}{\isasymN}{\isasymU}{\isasymM}{\isasymB}{\isasymE}{\isasymR}\ {\isacharcolon}{\kern0pt}{\isacharcolon}{\kern0pt}\ {\isachardoublequoteopen}{\isacharparenleft}{\kern0pt}{\isacharparenleft}{\kern0pt}{\isacharprime}{\kern0pt}{\isasymalpha}\ {\isasymRightarrow}\ {\isacharprime}{\kern0pt}{\isasymbeta}\ {\isasymRightarrow}\isanewline}%
\SNIP{definition:selectBrakeDisk----------------------1}{%
\ \ \ \ \ \ \ \ \ \ \ \ \ \ \ \ \ \ \ \ \ \ \ \ \ \ \ \ \ \ \ \ \ \ \ \ \ \ \ \ \ \ \ \ \ \ \ \ \ \ \ \ \ \ \ \ \ \ \ \ \ \ \ \ \ \ {\isasymlangle}{\isasymlangle}{\isacharprime}{\kern0pt}{\isasymalpha}{\isasymrangle}\isactrlsub {\isasymbottom}{\isasymrangle}\isactrlsub {\isasymbottom}{\isacharparenright}{\kern0pt}\ {\isasymRightarrow}\isanewline}%
\SNIP{definition:selectBrakeDisk----------------------2}{%
\ \ \ \ \ \ \ \ \ \ \ \ \ \ \ \ \ \ \ \ \ \ \ \ \ \ \ \ \ \ \ \ \ \ \ \ \ \ \ \ \ \ \ \ \ \ \ \ \ \ \ \ \ \ \ \ \ \ \ \ \ \ \ \ int\ {\isasymRightarrow}\ {\isacharprime}{\kern0pt}a{\isacharcolon}{\kern0pt}{\isacharcolon}{\kern0pt}null{\isacharparenright}{\kern0pt}\ {\isasymRightarrow}\isanewline}%
\SNIP{definition:selectBrakeDisk----------------------3}{%
\ \ \ \ \ \ \ \ \ \ \ \ \ \ \ \ \ \ \ \ \ \ \ \ \ \ \ \ \ \ \ \ \ \ \ \ \ \ \ \ \ \ \ \ \ \ \ \ \ \ \ \ \ \ \ \ \ \ \ \ \ \ {\isasymT}\isactrlsub B\isactrlsub r\isactrlsub a\isactrlsub k\isactrlsub e\isactrlsub D\isactrlsub i\isactrlsub s\isactrlsub k\ {\isasymRightarrow}\ {\isacharprime}{\kern0pt}a{\isachardoublequoteclose}\ \isakeywordTWO{where}\isanewline}%
\SNIP{definition:selectBrakeDisk----------------------4}{%
\ \ {\isachardoublequoteopen}select\isactrlsub B\isactrlsub r\isactrlsub a\isactrlsub k\isactrlsub e\isactrlsub D\isactrlsub i\isactrlsub s\isactrlsub k{\isasymH}{\isasymO}{\isasymL}{\isasymE}{\isasymA}{\isasymR}{\isasymR}{\isasymA}{\isasymN}{\isasymG}{\isasymE}{\isasymM}{\isasymE}{\isasymN}{\isasymT}{\isasymN}{\isasymU}{\isasymM}{\isasymB}{\isasymE}{\isasymR}\ f\ {\isasymequiv}\ {\isacharparenleft}{\kern0pt}{\isasymlambda}\ X{\isacharcolon}{\kern0pt}{\isacharcolon}{\kern0pt}{\isasymT}\isactrlsub B\isactrlsub r\isactrlsub a\isactrlsub k\isactrlsub e\isactrlsub D\isactrlsub i\isactrlsub s\isactrlsub k{\isachardot}{\kern0pt}\isanewline}%
\SNIP{definition:selectBrakeDisk----------------------5}{%
\ \ \ \ \ \ case\ X\ of\isanewline}%
\SNIP{definition:selectBrakeDisk----------------------6}{%
\ \ \ \ \ \ \ \ {\isacharparenleft}{\kern0pt}mk\isactrlsub B\isactrlsub r\isactrlsub a\isactrlsub k\isactrlsub e\isactrlsub D\isactrlsub i\isactrlsub s\isactrlsub k\ {\isacharparenleft}{\kern0pt}{\isacharunderscore}{\kern0pt}{\isacharcolon}{\kern0pt}{\isacharcolon}{\kern0pt}oid{\isacharparenright}{\kern0pt}\ {\isacharunderscore}{\kern0pt}\ {\isacharunderscore}{\kern0pt}\ {\isacharunderscore}{\kern0pt}\ {\isacharunderscore}{\kern0pt}\ {\isacharunderscore}{\kern0pt}\ {\isacharunderscore}{\kern0pt}\ {\isacharunderscore}{\kern0pt}\ {\isasymbottom}\ {\isacharunderscore}{\kern0pt}\ {\isacharunderscore}{\kern0pt}\ {\isacharunderscore}{\kern0pt}\ {\isacharunderscore}{\kern0pt}{\isacharparenright}{\kern0pt}\ \ \ {\isasymRightarrow}\ null\ {\isacharbar}{\kern0pt}\isanewline}%
\SNIP{definition:selectBrakeDisk----------------------7}{%
\ \ \ \ \ \ \ \ {\isacharparenleft}{\kern0pt}mk\isactrlsub B\isactrlsub r\isactrlsub a\isactrlsub k\isactrlsub e\isactrlsub D\isactrlsub i\isactrlsub s\isactrlsub k\ {\isacharparenleft}{\kern0pt}{\isacharunderscore}{\kern0pt}{\isacharcolon}{\kern0pt}{\isacharcolon}{\kern0pt}oid{\isacharparenright}{\kern0pt}\ {\isacharunderscore}{\kern0pt}\ {\isacharunderscore}{\kern0pt}\ {\isacharunderscore}{\kern0pt}\ {\isacharunderscore}{\kern0pt}\ {\isacharunderscore}{\kern0pt}\ {\isacharunderscore}{\kern0pt}\ {\isacharunderscore}{\kern0pt}\ {\isasymlfloor}mb{\isacharcolon}{\kern0pt}{\isacharcolon}{\kern0pt}int{\isasymrfloor}\ {\isacharunderscore}{\kern0pt}\ {\isacharunderscore}{\kern0pt}\ {\isacharunderscore}{\kern0pt}\ {\isacharunderscore}{\kern0pt}{\isacharparenright}{\kern0pt}\ {\isasymRightarrow}\isanewline}%
\SNIP{definition:selectBrakeDisk----------------------8}{%
\ \ \ \ \ \ \ \ \ \ f\ {\isacharparenleft}{\kern0pt}{\isasymlambda}\ {\isacharparenleft}{\kern0pt}x{\isacharcolon}{\kern0pt}{\isacharcolon}{\kern0pt}{\isacharprime}{\kern0pt}{\isasymalpha}{\isacharparenright}{\kern0pt}\ {\isacharparenleft}{\kern0pt}{\isacharunderscore}{\kern0pt}{\isacharcolon}{\kern0pt}{\isacharcolon}{\kern0pt}{\isacharprime}{\kern0pt}{\isasymbeta}{\isacharparenright}{\kern0pt}{\isachardot}{\kern0pt}\ {\isasymlfloor}{\isasymlfloor}x{\isasymrfloor}{\isasymrfloor}{\isacharparenright}{\kern0pt}\ mb{\isacharparenright}{\kern0pt}{\isachardoublequoteclose}}%
\SNIP{definition:selectBrakeDisk-------------------0}{%
\setisabellecontext{Brake{\isacharunderscore}{\kern0pt}System}%
\isakeywordONE{definition}\isamarkupfalse%
\ select\isactrlsub B\isactrlsub r\isactrlsub a\isactrlsub k\isactrlsub e\isactrlsub D\isactrlsub i\isactrlsub s\isactrlsub k{\isasymB}{\isasymO}{\isasymL}{\isasymT}{\isasymH}{\isasymO}{\isasymL}{\isasymE}{\isasymC}{\isasymI}{\isasymR}{\isasymC}{\isasymL}{\isasymE}{\isasymI}{\isasymN}{\isasymM}{\isasymM}\ {\isacharcolon}{\kern0pt}{\isacharcolon}{\kern0pt}\ {\isachardoublequoteopen}{\isacharparenleft}{\kern0pt}{\isacharparenleft}{\kern0pt}{\isacharprime}{\kern0pt}{\isasymalpha}\ {\isasymRightarrow}\ {\isacharprime}{\kern0pt}{\isasymbeta}\ {\isasymRightarrow}\isanewline}%
\SNIP{definition:selectBrakeDisk-------------------1}{%
\ \ \ \ \ \ \ \ \ \ \ \ \ \ \ \ \ \ \ \ \ \ \ \ \ \ \ \ \ \ \ \ \ \ \ \ \ \ \ \ \ \ \ \ \ \ \ \ \ \ \ \ \ \ \ \ \ \ \ \ {\isasymlangle}{\isasymlangle}{\isacharprime}{\kern0pt}{\isasymalpha}{\isasymrangle}\isactrlsub {\isasymbottom}{\isasymrangle}\isactrlsub {\isasymbottom}{\isacharparenright}{\kern0pt}\ {\isasymRightarrow}\isanewline}%
\SNIP{definition:selectBrakeDisk-------------------2}{%
\ \ \ \ \ \ \ \ \ \ \ \ \ \ \ \ \ \ \ \ \ \ \ \ \ \ \ \ \ \ \ \ \ \ \ \ \ \ \ \ \ \ \ \ \ \ \ \ \ \ \ \ \ \ \ \ \ \ int\ {\isasymRightarrow}\ {\isacharprime}{\kern0pt}a{\isacharcolon}{\kern0pt}{\isacharcolon}{\kern0pt}null{\isacharparenright}{\kern0pt}\ {\isasymRightarrow}\isanewline}%
\SNIP{definition:selectBrakeDisk-------------------3}{%
\ \ \ \ \ \ \ \ \ \ \ \ \ \ \ \ \ \ \ \ \ \ \ \ \ \ \ \ \ \ \ \ \ \ \ \ \ \ \ \ \ \ \ \ \ \ \ \ \ \ \ \ \ \ \ \ {\isasymT}\isactrlsub B\isactrlsub r\isactrlsub a\isactrlsub k\isactrlsub e\isactrlsub D\isactrlsub i\isactrlsub s\isactrlsub k\ {\isasymRightarrow}\ {\isacharprime}{\kern0pt}a{\isachardoublequoteclose}\ \isakeywordTWO{where}\isanewline}%
\SNIP{definition:selectBrakeDisk-------------------4}{%
\ \ {\isachardoublequoteopen}select\isactrlsub B\isactrlsub r\isactrlsub a\isactrlsub k\isactrlsub e\isactrlsub D\isactrlsub i\isactrlsub s\isactrlsub k{\isasymB}{\isasymO}{\isasymL}{\isasymT}{\isasymH}{\isasymO}{\isasymL}{\isasymE}{\isasymC}{\isasymI}{\isasymR}{\isasymC}{\isasymL}{\isasymE}{\isasymI}{\isasymN}{\isasymM}{\isasymM}\ f\ {\isasymequiv}\ {\isacharparenleft}{\kern0pt}{\isasymlambda}\ X{\isacharcolon}{\kern0pt}{\isacharcolon}{\kern0pt}{\isasymT}\isactrlsub B\isactrlsub r\isactrlsub a\isactrlsub k\isactrlsub e\isactrlsub D\isactrlsub i\isactrlsub s\isactrlsub k{\isachardot}{\kern0pt}\isanewline}%
\SNIP{definition:selectBrakeDisk-------------------5}{%
\ \ \ \ \ \ case\ X\ of\isanewline}%
\SNIP{definition:selectBrakeDisk-------------------6}{%
\ \ \ \ \ \ \ \ {\isacharparenleft}{\kern0pt}mk\isactrlsub B\isactrlsub r\isactrlsub a\isactrlsub k\isactrlsub e\isactrlsub D\isactrlsub i\isactrlsub s\isactrlsub k\ {\isacharparenleft}{\kern0pt}{\isacharunderscore}{\kern0pt}{\isacharcolon}{\kern0pt}{\isacharcolon}{\kern0pt}oid{\isacharparenright}{\kern0pt}\ {\isacharunderscore}{\kern0pt}\ {\isacharunderscore}{\kern0pt}\ {\isacharunderscore}{\kern0pt}\ {\isacharunderscore}{\kern0pt}\ {\isacharunderscore}{\kern0pt}\ {\isacharunderscore}{\kern0pt}\ {\isacharunderscore}{\kern0pt}\ {\isacharunderscore}{\kern0pt}\ {\isasymbottom}\ {\isacharunderscore}{\kern0pt}\ {\isacharunderscore}{\kern0pt}\ {\isacharunderscore}{\kern0pt}{\isacharparenright}{\kern0pt}\ \ \ {\isasymRightarrow}\ null\ {\isacharbar}{\kern0pt}\isanewline}%
\SNIP{definition:selectBrakeDisk-------------------7}{%
\ \ \ \ \ \ \ \ {\isacharparenleft}{\kern0pt}mk\isactrlsub B\isactrlsub r\isactrlsub a\isactrlsub k\isactrlsub e\isactrlsub D\isactrlsub i\isactrlsub s\isactrlsub k\ {\isacharparenleft}{\kern0pt}{\isacharunderscore}{\kern0pt}{\isacharcolon}{\kern0pt}{\isacharcolon}{\kern0pt}oid{\isacharparenright}{\kern0pt}\ {\isacharunderscore}{\kern0pt}\ {\isacharunderscore}{\kern0pt}\ {\isacharunderscore}{\kern0pt}\ {\isacharunderscore}{\kern0pt}\ {\isacharunderscore}{\kern0pt}\ {\isacharunderscore}{\kern0pt}\ {\isacharunderscore}{\kern0pt}\ {\isacharunderscore}{\kern0pt}\ {\isasymlfloor}mb{\isacharcolon}{\kern0pt}{\isacharcolon}{\kern0pt}int{\isasymrfloor}\ {\isacharunderscore}{\kern0pt}\ {\isacharunderscore}{\kern0pt}\ {\isacharunderscore}{\kern0pt}{\isacharparenright}{\kern0pt}\ {\isasymRightarrow}\isanewline}%
\SNIP{definition:selectBrakeDisk-------------------8}{%
\ \ \ \ \ \ \ \ \ \ f\ {\isacharparenleft}{\kern0pt}{\isasymlambda}\ {\isacharparenleft}{\kern0pt}x{\isacharcolon}{\kern0pt}{\isacharcolon}{\kern0pt}{\isacharprime}{\kern0pt}{\isasymalpha}{\isacharparenright}{\kern0pt}\ {\isacharparenleft}{\kern0pt}{\isacharunderscore}{\kern0pt}{\isacharcolon}{\kern0pt}{\isacharcolon}{\kern0pt}{\isacharprime}{\kern0pt}{\isasymbeta}{\isacharparenright}{\kern0pt}{\isachardot}{\kern0pt}\ {\isasymlfloor}{\isasymlfloor}x{\isasymrfloor}{\isasymrfloor}{\isacharparenright}{\kern0pt}\ mb{\isacharparenright}{\kern0pt}{\isachardoublequoteclose}}%
\SNIP{definition:selectBrakeDisk-----------------------0}{%
\setisabellecontext{Brake{\isacharunderscore}{\kern0pt}System}%
\isakeywordONE{definition}\isamarkupfalse%
\ select\isactrlsub B\isactrlsub r\isactrlsub a\isactrlsub k\isactrlsub e\isactrlsub D\isactrlsub i\isactrlsub s\isactrlsub k{\isasymB}{\isasymR}{\isasymA}{\isasymK}{\isasymE}{\isasymD}{\isasymI}{\isasymS}{\isasymK}{\isasymT}{\isasymH}{\isasymI}{\isasymC}{\isasymK}{\isasymN}{\isasymE}{\isasymS}{\isasymS}{\isasymI}{\isasymN}{\isasymM}{\isasymM}\ {\isacharcolon}{\kern0pt}{\isacharcolon}{\kern0pt}\ {\isachardoublequoteopen}{\isacharparenleft}{\kern0pt}{\isacharparenleft}{\kern0pt}{\isacharprime}{\kern0pt}{\isasymalpha}\ {\isasymRightarrow}\ {\isacharprime}{\kern0pt}{\isasymbeta}\ {\isasymRightarrow}\isanewline}%
\SNIP{definition:selectBrakeDisk-----------------------1}{%
\ \ \ \ \ \ \ \ \ \ \ \ \ \ \ \ \ \ \ \ \ \ \ \ \ \ \ \ \ \ \ \ \ \ \ \ \ \ \ \ \ \ \ \ \ \ \ \ \ \ \ \ \ \ \ \ \ \ \ \ \ \ \ \ \ \ {\isasymlangle}{\isasymlangle}{\isacharprime}{\kern0pt}{\isasymalpha}{\isasymrangle}\isactrlsub {\isasymbottom}{\isasymrangle}\isactrlsub {\isasymbottom}{\isacharparenright}{\kern0pt}\ {\isasymRightarrow}\isanewline}%
\SNIP{definition:selectBrakeDisk-----------------------2}{%
\ \ \ \ \ \ \ \ \ \ \ \ \ \ \ \ \ \ \ \ \ \ \ \ \ \ \ \ \ \ \ \ \ \ \ \ \ \ \ \ \ \ \ \ \ \ \ \ \ \ \ \ \ \ \ \ \ \ \ \ \ \ \ \ int\ {\isasymRightarrow}\ {\isacharprime}{\kern0pt}a{\isacharcolon}{\kern0pt}{\isacharcolon}{\kern0pt}null{\isacharparenright}{\kern0pt}\ {\isasymRightarrow}\isanewline}%
\SNIP{definition:selectBrakeDisk-----------------------3}{%
\ \ \ \ \ \ \ \ \ \ \ \ \ \ \ \ \ \ \ \ \ \ \ \ \ \ \ \ \ \ \ \ \ \ \ \ \ \ \ \ \ \ \ \ \ \ \ \ \ \ \ \ \ \ \ \ \ \ \ \ \ \ {\isasymT}\isactrlsub B\isactrlsub r\isactrlsub a\isactrlsub k\isactrlsub e\isactrlsub D\isactrlsub i\isactrlsub s\isactrlsub k\ {\isasymRightarrow}\ {\isacharprime}{\kern0pt}a{\isachardoublequoteclose}\ \isakeywordTWO{where}\isanewline}%
\SNIP{definition:selectBrakeDisk-----------------------4}{%
\ \ {\isachardoublequoteopen}select\isactrlsub B\isactrlsub r\isactrlsub a\isactrlsub k\isactrlsub e\isactrlsub D\isactrlsub i\isactrlsub s\isactrlsub k{\isasymB}{\isasymR}{\isasymA}{\isasymK}{\isasymE}{\isasymD}{\isasymI}{\isasymS}{\isasymK}{\isasymT}{\isasymH}{\isasymI}{\isasymC}{\isasymK}{\isasymN}{\isasymE}{\isasymS}{\isasymS}{\isasymI}{\isasymN}{\isasymM}{\isasymM}\ f\ {\isasymequiv}\ {\isacharparenleft}{\kern0pt}{\isasymlambda}\ X{\isacharcolon}{\kern0pt}{\isacharcolon}{\kern0pt}{\isasymT}\isactrlsub B\isactrlsub r\isactrlsub a\isactrlsub k\isactrlsub e\isactrlsub D\isactrlsub i\isactrlsub s\isactrlsub k{\isachardot}{\kern0pt}\isanewline}%
\SNIP{definition:selectBrakeDisk-----------------------5}{%
\ \ \ \ \ \ case\ X\ of\isanewline}%
\SNIP{definition:selectBrakeDisk-----------------------6}{%
\ \ \ \ \ \ \ \ {\isacharparenleft}{\kern0pt}mk\isactrlsub B\isactrlsub r\isactrlsub a\isactrlsub k\isactrlsub e\isactrlsub D\isactrlsub i\isactrlsub s\isactrlsub k\ {\isacharparenleft}{\kern0pt}{\isacharunderscore}{\kern0pt}{\isacharcolon}{\kern0pt}{\isacharcolon}{\kern0pt}oid{\isacharparenright}{\kern0pt}\ {\isacharunderscore}{\kern0pt}\ {\isacharunderscore}{\kern0pt}\ {\isacharunderscore}{\kern0pt}\ {\isacharunderscore}{\kern0pt}\ {\isacharunderscore}{\kern0pt}\ {\isacharunderscore}{\kern0pt}\ {\isacharunderscore}{\kern0pt}\ {\isacharunderscore}{\kern0pt}\ {\isacharunderscore}{\kern0pt}\ {\isasymbottom}\ {\isacharunderscore}{\kern0pt}\ {\isacharunderscore}{\kern0pt}{\isacharparenright}{\kern0pt}\ \ \ {\isasymRightarrow}\ null\ {\isacharbar}{\kern0pt}\isanewline}%
\SNIP{definition:selectBrakeDisk-----------------------7}{%
\ \ \ \ \ \ \ \ {\isacharparenleft}{\kern0pt}mk\isactrlsub B\isactrlsub r\isactrlsub a\isactrlsub k\isactrlsub e\isactrlsub D\isactrlsub i\isactrlsub s\isactrlsub k\ {\isacharparenleft}{\kern0pt}{\isacharunderscore}{\kern0pt}{\isacharcolon}{\kern0pt}{\isacharcolon}{\kern0pt}oid{\isacharparenright}{\kern0pt}\ {\isacharunderscore}{\kern0pt}\ {\isacharunderscore}{\kern0pt}\ {\isacharunderscore}{\kern0pt}\ {\isacharunderscore}{\kern0pt}\ {\isacharunderscore}{\kern0pt}\ {\isacharunderscore}{\kern0pt}\ {\isacharunderscore}{\kern0pt}\ {\isacharunderscore}{\kern0pt}\ {\isacharunderscore}{\kern0pt}\ {\isasymlfloor}mb{\isacharcolon}{\kern0pt}{\isacharcolon}{\kern0pt}int{\isasymrfloor}\ {\isacharunderscore}{\kern0pt}\ {\isacharunderscore}{\kern0pt}{\isacharparenright}{\kern0pt}\ {\isasymRightarrow}\isanewline}%
\SNIP{definition:selectBrakeDisk-----------------------8}{%
\ \ \ \ \ \ \ \ \ \ f\ {\isacharparenleft}{\kern0pt}{\isasymlambda}\ {\isacharparenleft}{\kern0pt}x{\isacharcolon}{\kern0pt}{\isacharcolon}{\kern0pt}{\isacharprime}{\kern0pt}{\isasymalpha}{\isacharparenright}{\kern0pt}\ {\isacharparenleft}{\kern0pt}{\isacharunderscore}{\kern0pt}{\isacharcolon}{\kern0pt}{\isacharcolon}{\kern0pt}{\isacharprime}{\kern0pt}{\isasymbeta}{\isacharparenright}{\kern0pt}{\isachardot}{\kern0pt}\ {\isasymlfloor}{\isasymlfloor}x{\isasymrfloor}{\isasymrfloor}{\isacharparenright}{\kern0pt}\ mb{\isacharparenright}{\kern0pt}{\isachardoublequoteclose}}%
\SNIP{definition:selectBrakeDisk---------------------0}{%
\setisabellecontext{Brake{\isacharunderscore}{\kern0pt}System}%
\isakeywordONE{definition}\isamarkupfalse%
\ select\isactrlsub B\isactrlsub r\isactrlsub a\isactrlsub k\isactrlsub e\isactrlsub D\isactrlsub i\isactrlsub s\isactrlsub k{\isasymM}{\isasymI}{\isasymN}{\isasymI}{\isasymM}{\isasymU}{\isasymM}{\isasymT}{\isasymH}{\isasymI}{\isasymC}{\isasymK}{\isasymN}{\isasymE}{\isasymS}{\isasymS}{\isasymI}{\isasymN}{\isasymM}{\isasymM}\ {\isacharcolon}{\kern0pt}{\isacharcolon}{\kern0pt}\ {\isachardoublequoteopen}{\isacharparenleft}{\kern0pt}{\isacharparenleft}{\kern0pt}{\isacharprime}{\kern0pt}{\isasymalpha}\ {\isasymRightarrow}\ {\isacharprime}{\kern0pt}{\isasymbeta}\ {\isasymRightarrow}\isanewline}%
\SNIP{definition:selectBrakeDisk---------------------1}{%
\ \ \ \ \ \ \ \ \ \ \ \ \ \ \ \ \ \ \ \ \ \ \ \ \ \ \ \ \ \ \ \ \ \ \ \ \ \ \ \ \ \ \ \ \ \ \ \ \ \ \ \ \ \ \ \ \ \ \ \ \ \ \ \ {\isasymlangle}{\isasymlangle}{\isacharprime}{\kern0pt}{\isasymalpha}{\isasymrangle}\isactrlsub {\isasymbottom}{\isasymrangle}\isactrlsub {\isasymbottom}{\isacharparenright}{\kern0pt}\ {\isasymRightarrow}\isanewline}%
\SNIP{definition:selectBrakeDisk---------------------2}{%
\ \ \ \ \ \ \ \ \ \ \ \ \ \ \ \ \ \ \ \ \ \ \ \ \ \ \ \ \ \ \ \ \ \ \ \ \ \ \ \ \ \ \ \ \ \ \ \ \ \ \ \ \ \ \ \ \ \ \ \ \ \ int\ {\isasymRightarrow}\ {\isacharprime}{\kern0pt}a{\isacharcolon}{\kern0pt}{\isacharcolon}{\kern0pt}null{\isacharparenright}{\kern0pt}\ {\isasymRightarrow}\isanewline}%
\SNIP{definition:selectBrakeDisk---------------------3}{%
\ \ \ \ \ \ \ \ \ \ \ \ \ \ \ \ \ \ \ \ \ \ \ \ \ \ \ \ \ \ \ \ \ \ \ \ \ \ \ \ \ \ \ \ \ \ \ \ \ \ \ \ \ \ \ \ \ \ \ \ {\isasymT}\isactrlsub B\isactrlsub r\isactrlsub a\isactrlsub k\isactrlsub e\isactrlsub D\isactrlsub i\isactrlsub s\isactrlsub k\ {\isasymRightarrow}\ {\isacharprime}{\kern0pt}a{\isachardoublequoteclose}\ \isakeywordTWO{where}\isanewline}%
\SNIP{definition:selectBrakeDisk---------------------4}{%
\ \ {\isachardoublequoteopen}select\isactrlsub B\isactrlsub r\isactrlsub a\isactrlsub k\isactrlsub e\isactrlsub D\isactrlsub i\isactrlsub s\isactrlsub k{\isasymM}{\isasymI}{\isasymN}{\isasymI}{\isasymM}{\isasymU}{\isasymM}{\isasymT}{\isasymH}{\isasymI}{\isasymC}{\isasymK}{\isasymN}{\isasymE}{\isasymS}{\isasymS}{\isasymI}{\isasymN}{\isasymM}{\isasymM}\ f\ {\isasymequiv}\ {\isacharparenleft}{\kern0pt}{\isasymlambda}\ X{\isacharcolon}{\kern0pt}{\isacharcolon}{\kern0pt}{\isasymT}\isactrlsub B\isactrlsub r\isactrlsub a\isactrlsub k\isactrlsub e\isactrlsub D\isactrlsub i\isactrlsub s\isactrlsub k{\isachardot}{\kern0pt}\isanewline}%
\SNIP{definition:selectBrakeDisk---------------------5}{%
\ \ \ \ \ \ case\ X\ of\isanewline}%
\SNIP{definition:selectBrakeDisk---------------------6}{%
\ \ \ \ \ \ \ \ {\isacharparenleft}{\kern0pt}mk\isactrlsub B\isactrlsub r\isactrlsub a\isactrlsub k\isactrlsub e\isactrlsub D\isactrlsub i\isactrlsub s\isactrlsub k\ {\isacharparenleft}{\kern0pt}{\isacharunderscore}{\kern0pt}{\isacharcolon}{\kern0pt}{\isacharcolon}{\kern0pt}oid{\isacharparenright}{\kern0pt}\ {\isacharunderscore}{\kern0pt}\ {\isacharunderscore}{\kern0pt}\ {\isacharunderscore}{\kern0pt}\ {\isacharunderscore}{\kern0pt}\ {\isacharunderscore}{\kern0pt}\ {\isacharunderscore}{\kern0pt}\ {\isacharunderscore}{\kern0pt}\ {\isacharunderscore}{\kern0pt}\ {\isacharunderscore}{\kern0pt}\ {\isacharunderscore}{\kern0pt}\ {\isasymbottom}\ {\isacharunderscore}{\kern0pt}{\isacharparenright}{\kern0pt}\ \ \ {\isasymRightarrow}\ null\ {\isacharbar}{\kern0pt}\isanewline}%
\SNIP{definition:selectBrakeDisk---------------------7}{%
\ \ \ \ \ \ \ \ {\isacharparenleft}{\kern0pt}mk\isactrlsub B\isactrlsub r\isactrlsub a\isactrlsub k\isactrlsub e\isactrlsub D\isactrlsub i\isactrlsub s\isactrlsub k\ {\isacharparenleft}{\kern0pt}{\isacharunderscore}{\kern0pt}{\isacharcolon}{\kern0pt}{\isacharcolon}{\kern0pt}oid{\isacharparenright}{\kern0pt}\ {\isacharunderscore}{\kern0pt}\ {\isacharunderscore}{\kern0pt}\ {\isacharunderscore}{\kern0pt}\ {\isacharunderscore}{\kern0pt}\ {\isacharunderscore}{\kern0pt}\ {\isacharunderscore}{\kern0pt}\ {\isacharunderscore}{\kern0pt}\ {\isacharunderscore}{\kern0pt}\ {\isacharunderscore}{\kern0pt}\ {\isacharunderscore}{\kern0pt}\ {\isasymlfloor}mb{\isacharcolon}{\kern0pt}{\isacharcolon}{\kern0pt}int{\isasymrfloor}\ {\isacharunderscore}{\kern0pt}{\isacharparenright}{\kern0pt}\ {\isasymRightarrow}\isanewline}%
\SNIP{definition:selectBrakeDisk---------------------8}{%
\ \ \ \ \ \ \ \ \ \ f\ {\isacharparenleft}{\kern0pt}{\isasymlambda}\ {\isacharparenleft}{\kern0pt}x{\isacharcolon}{\kern0pt}{\isacharcolon}{\kern0pt}{\isacharprime}{\kern0pt}{\isasymalpha}{\isacharparenright}{\kern0pt}\ {\isacharparenleft}{\kern0pt}{\isacharunderscore}{\kern0pt}{\isacharcolon}{\kern0pt}{\isacharcolon}{\kern0pt}{\isacharprime}{\kern0pt}{\isasymbeta}{\isacharparenright}{\kern0pt}{\isachardot}{\kern0pt}\ {\isasymlfloor}{\isasymlfloor}x{\isasymrfloor}{\isasymrfloor}{\isacharparenright}{\kern0pt}\ mb{\isacharparenright}{\kern0pt}{\isachardoublequoteclose}}%
\SNIP{definition:selectBrakeDisk-----------0}{%
\setisabellecontext{Brake{\isacharunderscore}{\kern0pt}System}%
\isakeywordONE{definition}\isamarkupfalse%
\ select\isactrlsub B\isactrlsub r\isactrlsub a\isactrlsub k\isactrlsub e\isactrlsub D\isactrlsub i\isactrlsub s\isactrlsub k{\isasymV}{\isasymE}{\isasymN}{\isasymT}{\isasymI}{\isasymL}{\isasymA}{\isasymT}{\isasymE}{\isasymD}\ {\isacharcolon}{\kern0pt}{\isacharcolon}{\kern0pt}\ {\isachardoublequoteopen}{\isacharparenleft}{\kern0pt}{\isacharparenleft}{\kern0pt}{\isacharprime}{\kern0pt}{\isasymalpha}\ {\isasymRightarrow}\ {\isacharprime}{\kern0pt}{\isasymbeta}\ {\isasymRightarrow}\ {\isasymlangle}{\isasymlangle}{\isacharprime}{\kern0pt}{\isasymalpha}{\isasymrangle}\isactrlsub {\isasymbottom}{\isasymrangle}\isactrlsub {\isasymbottom}{\isacharparenright}{\kern0pt}\ {\isasymRightarrow}\isanewline}%
\SNIP{definition:selectBrakeDisk-----------1}{%
\ \ \ \ \ \ \ \ \ \ \ \ \ \ \ \ \ \ \ \ \ \ \ \ \ \ \ \ \ \ \ \ \ \ \ \ \ \ \ \ \ \ \ \ \ \ bool\ {\isasymRightarrow}\ {\isacharprime}{\kern0pt}a{\isacharcolon}{\kern0pt}{\isacharcolon}{\kern0pt}null{\isacharparenright}{\kern0pt}\ {\isasymRightarrow}\isanewline}%
\SNIP{definition:selectBrakeDisk-----------2}{%
\ \ \ \ \ \ \ \ \ \ \ \ \ \ \ \ \ \ \ \ \ \ \ \ \ \ \ \ \ \ \ \ \ \ \ \ \ \ \ \ \ \ \ \ {\isasymT}\isactrlsub B\isactrlsub r\isactrlsub a\isactrlsub k\isactrlsub e\isactrlsub D\isactrlsub i\isactrlsub s\isactrlsub k\ {\isasymRightarrow}\ {\isacharprime}{\kern0pt}a{\isachardoublequoteclose}\ \isakeywordTWO{where}\isanewline}%
\SNIP{definition:selectBrakeDisk-----------3}{%
\ \ {\isachardoublequoteopen}select\isactrlsub B\isactrlsub r\isactrlsub a\isactrlsub k\isactrlsub e\isactrlsub D\isactrlsub i\isactrlsub s\isactrlsub k{\isasymV}{\isasymE}{\isasymN}{\isasymT}{\isasymI}{\isasymL}{\isasymA}{\isasymT}{\isasymE}{\isasymD}\ f\ {\isasymequiv}\ {\isacharparenleft}{\kern0pt}{\isasymlambda}\ X{\isacharcolon}{\kern0pt}{\isacharcolon}{\kern0pt}{\isasymT}\isactrlsub B\isactrlsub r\isactrlsub a\isactrlsub k\isactrlsub e\isactrlsub D\isactrlsub i\isactrlsub s\isactrlsub k{\isachardot}{\kern0pt}\isanewline}%
\SNIP{definition:selectBrakeDisk-----------4}{%
\ \ \ \ \ \ case\ X\ of\isanewline}%
\SNIP{definition:selectBrakeDisk-----------5}{%
\ \ \ \ \ \ \ \ {\isacharparenleft}{\kern0pt}mk\isactrlsub B\isactrlsub r\isactrlsub a\isactrlsub k\isactrlsub e\isactrlsub D\isactrlsub i\isactrlsub s\isactrlsub k\ {\isacharparenleft}{\kern0pt}{\isacharunderscore}{\kern0pt}{\isacharcolon}{\kern0pt}{\isacharcolon}{\kern0pt}oid{\isacharparenright}{\kern0pt}\ {\isacharunderscore}{\kern0pt}\ {\isacharunderscore}{\kern0pt}\ {\isacharunderscore}{\kern0pt}\ {\isacharunderscore}{\kern0pt}\ {\isacharunderscore}{\kern0pt}\ {\isacharunderscore}{\kern0pt}\ {\isacharunderscore}{\kern0pt}\ {\isacharunderscore}{\kern0pt}\ {\isacharunderscore}{\kern0pt}\ {\isacharunderscore}{\kern0pt}\ {\isacharunderscore}{\kern0pt}\ {\isasymbottom}{\isacharparenright}{\kern0pt}\ \ \ {\isasymRightarrow}\ null\ {\isacharbar}{\kern0pt}\isanewline}%
\SNIP{definition:selectBrakeDisk-----------6}{%
\ \ \ \ \ \ \ \ {\isacharparenleft}{\kern0pt}mk\isactrlsub B\isactrlsub r\isactrlsub a\isactrlsub k\isactrlsub e\isactrlsub D\isactrlsub i\isactrlsub s\isactrlsub k\ {\isacharparenleft}{\kern0pt}{\isacharunderscore}{\kern0pt}{\isacharcolon}{\kern0pt}{\isacharcolon}{\kern0pt}oid{\isacharparenright}{\kern0pt}\ {\isacharunderscore}{\kern0pt}\ {\isacharunderscore}{\kern0pt}\ {\isacharunderscore}{\kern0pt}\ {\isacharunderscore}{\kern0pt}\ {\isacharunderscore}{\kern0pt}\ {\isacharunderscore}{\kern0pt}\ {\isacharunderscore}{\kern0pt}\ {\isacharunderscore}{\kern0pt}\ {\isacharunderscore}{\kern0pt}\ {\isacharunderscore}{\kern0pt}\ {\isacharunderscore}{\kern0pt}\ {\isasymlfloor}mb{\isacharcolon}{\kern0pt}{\isacharcolon}{\kern0pt}bool{\isasymrfloor}{\isacharparenright}{\kern0pt}\ {\isasymRightarrow}\isanewline}%
\SNIP{definition:selectBrakeDisk-----------7}{%
\ \ \ \ \ \ \ \ \ \ f\ {\isacharparenleft}{\kern0pt}{\isasymlambda}\ {\isacharparenleft}{\kern0pt}x{\isacharcolon}{\kern0pt}{\isacharcolon}{\kern0pt}{\isacharprime}{\kern0pt}{\isasymalpha}{\isacharparenright}{\kern0pt}\ {\isacharparenleft}{\kern0pt}{\isacharunderscore}{\kern0pt}{\isacharcolon}{\kern0pt}{\isacharcolon}{\kern0pt}{\isacharprime}{\kern0pt}{\isasymbeta}{\isacharparenright}{\kern0pt}{\isachardot}{\kern0pt}\ {\isasymlfloor}{\isasymlfloor}x{\isasymrfloor}{\isasymrfloor}{\isacharparenright}{\kern0pt}\ mb{\isacharparenright}{\kern0pt}{\isachardoublequoteclose}}%
\SNIP{definition:selectBrakePad------------------0}{%
\setisabellecontext{Brake{\isacharunderscore}{\kern0pt}System}%
\isakeywordONE{definition}\isamarkupfalse%
\ select\isactrlsub B\isactrlsub r\isactrlsub a\isactrlsub k\isactrlsub e\isactrlsub P\isactrlsub a\isactrlsub d{\isasymS}{\isasymP}{\isasymE}{\isasymC}{\isasymI}{\isasymF}{\isasymI}{\isasymC}{\isasymA}{\isasymT}{\isasymI}{\isasymO}{\isasymN}{\isasymT}{\isasymY}{\isasymP}{\isasymE}\ {\isacharcolon}{\kern0pt}{\isacharcolon}{\kern0pt}\ {\isachardoublequoteopen}{\isacharparenleft}{\kern0pt}{\isacharparenleft}{\kern0pt}{\isacharprime}{\kern0pt}{\isasymalpha}\ {\isasymRightarrow}\ {\isacharprime}{\kern0pt}{\isasymbeta}\ {\isasymRightarrow}\ {\isasymlangle}{\isasymlangle}{\isacharprime}{\kern0pt}{\isasymalpha}{\isasymrangle}\isactrlsub {\isasymbottom}{\isasymrangle}\isactrlsub {\isasymbottom}{\isacharparenright}{\kern0pt}\ {\isasymRightarrow}\isanewline}%
\SNIP{definition:selectBrakePad------------------1}{%
\ \ \ \ \ \ \ \ \ \ \ \ \ \ \ \ \ \ \ \ \ \ \ \ \ \ \ \ \ \ \ \ \ \ \ \ \ \ \ \ \ \ \ \ \ \ \ \ \ \ \ \ string\ {\isasymRightarrow}\ {\isacharprime}{\kern0pt}a{\isacharcolon}{\kern0pt}{\isacharcolon}{\kern0pt}null{\isacharparenright}{\kern0pt}\ {\isasymRightarrow}\isanewline}%
\SNIP{definition:selectBrakePad------------------2}{%
\ \ \ \ \ \ \ \ \ \ \ \ \ \ \ \ \ \ \ \ \ \ \ \ \ \ \ \ \ \ \ \ \ \ \ \ \ \ \ \ \ \ \ \ \ \ \ \ \ \ {\isasymT}\isactrlsub B\isactrlsub r\isactrlsub a\isactrlsub k\isactrlsub e\isactrlsub P\isactrlsub a\isactrlsub d\ {\isasymRightarrow}\ {\isacharprime}{\kern0pt}a{\isachardoublequoteclose}\ \isakeywordTWO{where}\isanewline}%
\SNIP{definition:selectBrakePad------------------3}{%
\ \ {\isachardoublequoteopen}select\isactrlsub B\isactrlsub r\isactrlsub a\isactrlsub k\isactrlsub e\isactrlsub P\isactrlsub a\isactrlsub d{\isasymS}{\isasymP}{\isasymE}{\isasymC}{\isasymI}{\isasymF}{\isasymI}{\isasymC}{\isasymA}{\isasymT}{\isasymI}{\isasymO}{\isasymN}{\isasymT}{\isasymY}{\isasymP}{\isasymE}\ f\ {\isasymequiv}\ {\isacharparenleft}{\kern0pt}{\isasymlambda}\ X{\isacharcolon}{\kern0pt}{\isacharcolon}{\kern0pt}{\isasymT}\isactrlsub B\isactrlsub r\isactrlsub a\isactrlsub k\isactrlsub e\isactrlsub P\isactrlsub a\isactrlsub d{\isachardot}{\kern0pt}\isanewline}%
\SNIP{definition:selectBrakePad------------------4}{%
\ \ \ \ \ \ case\ X\ of\isanewline}%
\SNIP{definition:selectBrakePad------------------5}{%
\ \ \ \ \ \ \ \ {\isacharparenleft}{\kern0pt}mk\isactrlsub B\isactrlsub r\isactrlsub a\isactrlsub k\isactrlsub e\isactrlsub P\isactrlsub a\isactrlsub d\ {\isacharparenleft}{\kern0pt}{\isacharunderscore}{\kern0pt}{\isacharcolon}{\kern0pt}{\isacharcolon}{\kern0pt}oid{\isacharparenright}{\kern0pt}\ {\isasymbottom}\ {\isacharunderscore}{\kern0pt}\ {\isacharunderscore}{\kern0pt}\ {\isacharunderscore}{\kern0pt}\ {\isacharunderscore}{\kern0pt}\ {\isacharunderscore}{\kern0pt}\ {\isacharunderscore}{\kern0pt}\ {\isacharunderscore}{\kern0pt}{\isacharparenright}{\kern0pt}\ \ \ {\isasymRightarrow}\ null\ {\isacharbar}{\kern0pt}\isanewline}%
\SNIP{definition:selectBrakePad------------------6}{%
\ \ \ \ \ \ \ \ {\isacharparenleft}{\kern0pt}mk\isactrlsub B\isactrlsub r\isactrlsub a\isactrlsub k\isactrlsub e\isactrlsub P\isactrlsub a\isactrlsub d\ {\isacharparenleft}{\kern0pt}{\isacharunderscore}{\kern0pt}{\isacharcolon}{\kern0pt}{\isacharcolon}{\kern0pt}oid{\isacharparenright}{\kern0pt}\ {\isasymlfloor}mb{\isacharcolon}{\kern0pt}{\isacharcolon}{\kern0pt}string{\isasymrfloor}\ {\isacharunderscore}{\kern0pt}\ {\isacharunderscore}{\kern0pt}\ {\isacharunderscore}{\kern0pt}\ {\isacharunderscore}{\kern0pt}\ {\isacharunderscore}{\kern0pt}\ {\isacharunderscore}{\kern0pt}\ {\isacharunderscore}{\kern0pt}{\isacharparenright}{\kern0pt}\ {\isasymRightarrow}\isanewline}%
\SNIP{definition:selectBrakePad------------------7}{%
\ \ \ \ \ \ \ \ \ \ f\ {\isacharparenleft}{\kern0pt}{\isasymlambda}\ {\isacharparenleft}{\kern0pt}x{\isacharcolon}{\kern0pt}{\isacharcolon}{\kern0pt}{\isacharprime}{\kern0pt}{\isasymalpha}{\isacharparenright}{\kern0pt}\ {\isacharparenleft}{\kern0pt}{\isacharunderscore}{\kern0pt}{\isacharcolon}{\kern0pt}{\isacharcolon}{\kern0pt}{\isacharprime}{\kern0pt}{\isasymbeta}{\isacharparenright}{\kern0pt}{\isachardot}{\kern0pt}\ {\isasymlfloor}{\isasymlfloor}x{\isasymrfloor}{\isasymrfloor}{\isacharparenright}{\kern0pt}\ mb{\isacharparenright}{\kern0pt}{\isachardoublequoteclose}}%
\SNIP{definition:selectBrakePad-----------0}{%
\setisabellecontext{Brake{\isacharunderscore}{\kern0pt}System}%
\isakeywordONE{definition}\isamarkupfalse%
\ select\isactrlsub B\isactrlsub r\isactrlsub a\isactrlsub k\isactrlsub e\isactrlsub P\isactrlsub a\isactrlsub d{\isasymO}{\isasymE}{\isasymM}{\isacharunderscore}{\kern0pt}{\isasymN}{\isasymU}{\isasymM}{\isasymB}{\isasymE}{\isasymR}\ {\isacharcolon}{\kern0pt}{\isacharcolon}{\kern0pt}\ {\isachardoublequoteopen}{\isacharparenleft}{\kern0pt}{\isacharparenleft}{\kern0pt}{\isacharprime}{\kern0pt}{\isasymalpha}\ {\isasymRightarrow}\ {\isacharprime}{\kern0pt}{\isasymbeta}\ {\isasymRightarrow}\ {\isasymlangle}{\isasymlangle}{\isacharprime}{\kern0pt}{\isasymalpha}{\isasymrangle}\isactrlsub {\isasymbottom}{\isasymrangle}\isactrlsub {\isasymbottom}{\isacharparenright}{\kern0pt}\ {\isasymRightarrow}\isanewline}%
\SNIP{definition:selectBrakePad-----------1}{%
\ \ \ \ \ \ \ \ \ \ \ \ \ \ \ \ \ \ \ \ \ \ \ \ \ \ \ \ \ \ \ \ \ \ \ \ \ \ \ \ \ \ \ \ \ \ \ \ int\ {\isasymRightarrow}\ {\isacharprime}{\kern0pt}a{\isacharcolon}{\kern0pt}{\isacharcolon}{\kern0pt}null{\isacharparenright}{\kern0pt}\ {\isasymRightarrow}\isanewline}%
\SNIP{definition:selectBrakePad-----------2}{%
\ \ \ \ \ \ \ \ \ \ \ \ \ \ \ \ \ \ \ \ \ \ \ \ \ \ \ \ \ \ \ \ \ \ \ \ \ \ \ \ \ \ \ \ \ \ {\isasymT}\isactrlsub B\isactrlsub r\isactrlsub a\isactrlsub k\isactrlsub e\isactrlsub P\isactrlsub a\isactrlsub d\ {\isasymRightarrow}\ {\isacharprime}{\kern0pt}a{\isachardoublequoteclose}\ \isakeywordTWO{where}\isanewline}%
\SNIP{definition:selectBrakePad-----------3}{%
\ \ {\isachardoublequoteopen}select\isactrlsub B\isactrlsub r\isactrlsub a\isactrlsub k\isactrlsub e\isactrlsub P\isactrlsub a\isactrlsub d{\isasymO}{\isasymE}{\isasymM}{\isacharunderscore}{\kern0pt}{\isasymN}{\isasymU}{\isasymM}{\isasymB}{\isasymE}{\isasymR}\ f\ {\isasymequiv}\ {\isacharparenleft}{\kern0pt}{\isasymlambda}\ X{\isacharcolon}{\kern0pt}{\isacharcolon}{\kern0pt}{\isasymT}\isactrlsub B\isactrlsub r\isactrlsub a\isactrlsub k\isactrlsub e\isactrlsub P\isactrlsub a\isactrlsub d{\isachardot}{\kern0pt}\isanewline}%
\SNIP{definition:selectBrakePad-----------4}{%
\ \ \ \ \ \ case\ X\ of\isanewline}%
\SNIP{definition:selectBrakePad-----------5}{%
\ \ \ \ \ \ \ \ {\isacharparenleft}{\kern0pt}mk\isactrlsub B\isactrlsub r\isactrlsub a\isactrlsub k\isactrlsub e\isactrlsub P\isactrlsub a\isactrlsub d\ {\isacharparenleft}{\kern0pt}{\isacharunderscore}{\kern0pt}{\isacharcolon}{\kern0pt}{\isacharcolon}{\kern0pt}oid{\isacharparenright}{\kern0pt}\ {\isacharunderscore}{\kern0pt}\ {\isasymbottom}\ {\isacharunderscore}{\kern0pt}\ {\isacharunderscore}{\kern0pt}\ {\isacharunderscore}{\kern0pt}\ {\isacharunderscore}{\kern0pt}\ {\isacharunderscore}{\kern0pt}\ {\isacharunderscore}{\kern0pt}{\isacharparenright}{\kern0pt}\ \ \ {\isasymRightarrow}\ null\ {\isacharbar}{\kern0pt}\isanewline}%
\SNIP{definition:selectBrakePad-----------6}{%
\ \ \ \ \ \ \ \ {\isacharparenleft}{\kern0pt}mk\isactrlsub B\isactrlsub r\isactrlsub a\isactrlsub k\isactrlsub e\isactrlsub P\isactrlsub a\isactrlsub d\ {\isacharparenleft}{\kern0pt}{\isacharunderscore}{\kern0pt}{\isacharcolon}{\kern0pt}{\isacharcolon}{\kern0pt}oid{\isacharparenright}{\kern0pt}\ {\isacharunderscore}{\kern0pt}\ {\isasymlfloor}mb{\isacharcolon}{\kern0pt}{\isacharcolon}{\kern0pt}int{\isasymrfloor}\ {\isacharunderscore}{\kern0pt}\ {\isacharunderscore}{\kern0pt}\ {\isacharunderscore}{\kern0pt}\ {\isacharunderscore}{\kern0pt}\ {\isacharunderscore}{\kern0pt}\ {\isacharunderscore}{\kern0pt}{\isacharparenright}{\kern0pt}\ {\isasymRightarrow}\isanewline}%
\SNIP{definition:selectBrakePad-----------7}{%
\ \ \ \ \ \ \ \ \ \ f\ {\isacharparenleft}{\kern0pt}{\isasymlambda}\ {\isacharparenleft}{\kern0pt}x{\isacharcolon}{\kern0pt}{\isacharcolon}{\kern0pt}{\isacharprime}{\kern0pt}{\isasymalpha}{\isacharparenright}{\kern0pt}\ {\isacharparenleft}{\kern0pt}{\isacharunderscore}{\kern0pt}{\isacharcolon}{\kern0pt}{\isacharcolon}{\kern0pt}{\isacharprime}{\kern0pt}{\isasymbeta}{\isacharparenright}{\kern0pt}{\isachardot}{\kern0pt}\ {\isasymlfloor}{\isasymlfloor}x{\isasymrfloor}{\isasymrfloor}{\isacharparenright}{\kern0pt}\ mb{\isacharparenright}{\kern0pt}{\isachardoublequoteclose}}%
\SNIP{definition:selectBrakePad----------------0}{%
\setisabellecontext{Brake{\isacharunderscore}{\kern0pt}System}%
\isakeywordONE{definition}\isamarkupfalse%
\ select\isactrlsub B\isactrlsub r\isactrlsub a\isactrlsub k\isactrlsub e\isactrlsub P\isactrlsub a\isactrlsub d{\isasymF}{\isasymI}{\isasymT}{\isasymT}{\isasymI}{\isasymN}{\isasymG}{\isasymP}{\isasymO}{\isasymS}{\isasymI}{\isasymT}{\isasymI}{\isasymO}{\isasymN}\ {\isacharcolon}{\kern0pt}{\isacharcolon}{\kern0pt}\ {\isachardoublequoteopen}{\isacharparenleft}{\kern0pt}{\isacharparenleft}{\kern0pt}{\isacharprime}{\kern0pt}{\isasymalpha}\ {\isasymRightarrow}\ {\isacharprime}{\kern0pt}{\isasymbeta}\ {\isasymRightarrow}\ {\isasymlangle}{\isasymlangle}{\isacharprime}{\kern0pt}{\isasymalpha}{\isasymrangle}\isactrlsub {\isasymbottom}{\isasymrangle}\isactrlsub {\isasymbottom}{\isacharparenright}{\kern0pt}\ {\isasymRightarrow}\isanewline}%
\SNIP{definition:selectBrakePad----------------1}{%
\ \ \ \ \ \ \ \ \ \ \ \ \ \ \ \ \ \ \ \ \ \ \ \ \ \ \ \ \ \ \ \ \ \ \ \ \ \ \ \ \ \ \ \ \ \ \ \ \ \ string\ {\isasymRightarrow}\ {\isacharprime}{\kern0pt}a{\isacharcolon}{\kern0pt}{\isacharcolon}{\kern0pt}null{\isacharparenright}{\kern0pt}\ {\isasymRightarrow}\isanewline}%
\SNIP{definition:selectBrakePad----------------2}{%
\ \ \ \ \ \ \ \ \ \ \ \ \ \ \ \ \ \ \ \ \ \ \ \ \ \ \ \ \ \ \ \ \ \ \ \ \ \ \ \ \ \ \ \ \ \ \ \ {\isasymT}\isactrlsub B\isactrlsub r\isactrlsub a\isactrlsub k\isactrlsub e\isactrlsub P\isactrlsub a\isactrlsub d\ {\isasymRightarrow}\ {\isacharprime}{\kern0pt}a{\isachardoublequoteclose}\ \isakeywordTWO{where}\isanewline}%
\SNIP{definition:selectBrakePad----------------3}{%
\ \ {\isachardoublequoteopen}select\isactrlsub B\isactrlsub r\isactrlsub a\isactrlsub k\isactrlsub e\isactrlsub P\isactrlsub a\isactrlsub d{\isasymF}{\isasymI}{\isasymT}{\isasymT}{\isasymI}{\isasymN}{\isasymG}{\isasymP}{\isasymO}{\isasymS}{\isasymI}{\isasymT}{\isasymI}{\isasymO}{\isasymN}\ f\ {\isasymequiv}\ {\isacharparenleft}{\kern0pt}{\isasymlambda}\ X{\isacharcolon}{\kern0pt}{\isacharcolon}{\kern0pt}{\isasymT}\isactrlsub B\isactrlsub r\isactrlsub a\isactrlsub k\isactrlsub e\isactrlsub P\isactrlsub a\isactrlsub d{\isachardot}{\kern0pt}\isanewline}%
\SNIP{definition:selectBrakePad----------------4}{%
\ \ \ \ \ \ case\ X\ of\isanewline}%
\SNIP{definition:selectBrakePad----------------5}{%
\ \ \ \ \ \ \ \ {\isacharparenleft}{\kern0pt}mk\isactrlsub B\isactrlsub r\isactrlsub a\isactrlsub k\isactrlsub e\isactrlsub P\isactrlsub a\isactrlsub d\ {\isacharparenleft}{\kern0pt}{\isacharunderscore}{\kern0pt}{\isacharcolon}{\kern0pt}{\isacharcolon}{\kern0pt}oid{\isacharparenright}{\kern0pt}\ {\isacharunderscore}{\kern0pt}\ {\isacharunderscore}{\kern0pt}\ {\isasymbottom}\ {\isacharunderscore}{\kern0pt}\ {\isacharunderscore}{\kern0pt}\ {\isacharunderscore}{\kern0pt}\ {\isacharunderscore}{\kern0pt}\ {\isacharunderscore}{\kern0pt}{\isacharparenright}{\kern0pt}\ \ \ {\isasymRightarrow}\ null\ {\isacharbar}{\kern0pt}\isanewline}%
\SNIP{definition:selectBrakePad----------------6}{%
\ \ \ \ \ \ \ \ {\isacharparenleft}{\kern0pt}mk\isactrlsub B\isactrlsub r\isactrlsub a\isactrlsub k\isactrlsub e\isactrlsub P\isactrlsub a\isactrlsub d\ {\isacharparenleft}{\kern0pt}{\isacharunderscore}{\kern0pt}{\isacharcolon}{\kern0pt}{\isacharcolon}{\kern0pt}oid{\isacharparenright}{\kern0pt}\ {\isacharunderscore}{\kern0pt}\ {\isacharunderscore}{\kern0pt}\ {\isasymlfloor}mb{\isacharcolon}{\kern0pt}{\isacharcolon}{\kern0pt}string{\isasymrfloor}\ {\isacharunderscore}{\kern0pt}\ {\isacharunderscore}{\kern0pt}\ {\isacharunderscore}{\kern0pt}\ {\isacharunderscore}{\kern0pt}\ {\isacharunderscore}{\kern0pt}{\isacharparenright}{\kern0pt}\ {\isasymRightarrow}\isanewline}%
\SNIP{definition:selectBrakePad----------------7}{%
\ \ \ \ \ \ \ \ \ \ f\ {\isacharparenleft}{\kern0pt}{\isasymlambda}\ {\isacharparenleft}{\kern0pt}x{\isacharcolon}{\kern0pt}{\isacharcolon}{\kern0pt}{\isacharprime}{\kern0pt}{\isasymalpha}{\isacharparenright}{\kern0pt}\ {\isacharparenleft}{\kern0pt}{\isacharunderscore}{\kern0pt}{\isacharcolon}{\kern0pt}{\isacharcolon}{\kern0pt}{\isacharprime}{\kern0pt}{\isasymbeta}{\isacharparenright}{\kern0pt}{\isachardot}{\kern0pt}\ {\isasymlfloor}{\isasymlfloor}x{\isasymrfloor}{\isasymrfloor}{\isacharparenright}{\kern0pt}\ mb{\isacharparenright}{\kern0pt}{\isachardoublequoteclose}}%
\SNIP{definition:selectBrakePad---0}{%
\setisabellecontext{Brake{\isacharunderscore}{\kern0pt}System}%
\isakeywordONE{definition}\isamarkupfalse%
\ select\isactrlsub B\isactrlsub r\isactrlsub a\isactrlsub k\isactrlsub e\isactrlsub P\isactrlsub a\isactrlsub d{\isasymI}{\isasymD}\ {\isacharcolon}{\kern0pt}{\isacharcolon}{\kern0pt}\ {\isachardoublequoteopen}{\isacharparenleft}{\kern0pt}{\isacharparenleft}{\kern0pt}{\isacharprime}{\kern0pt}{\isasymalpha}\ {\isasymRightarrow}\ {\isacharprime}{\kern0pt}{\isasymbeta}\ {\isasymRightarrow}\ {\isasymlangle}{\isasymlangle}{\isacharprime}{\kern0pt}{\isasymalpha}{\isasymrangle}\isactrlsub {\isasymbottom}{\isasymrangle}\isactrlsub {\isasymbottom}{\isacharparenright}{\kern0pt}\ {\isasymRightarrow}\ string\ {\isasymRightarrow}\ {\isacharprime}{\kern0pt}a{\isacharcolon}{\kern0pt}{\isacharcolon}{\kern0pt}null{\isacharparenright}{\kern0pt}\ {\isasymRightarrow}\isanewline}%
\SNIP{definition:selectBrakePad---1}{%
\ \ \ \ \ \ \ \ \ \ \ \ \ \ \ \ \ \ \ \ \ \ \ \ \ \ \ \ \ \ \ \ \ \ {\isasymT}\isactrlsub B\isactrlsub r\isactrlsub a\isactrlsub k\isactrlsub e\isactrlsub P\isactrlsub a\isactrlsub d\ {\isasymRightarrow}\ {\isacharprime}{\kern0pt}a{\isachardoublequoteclose}\ \isakeywordTWO{where}\isanewline}%
\SNIP{definition:selectBrakePad---2}{%
\ \ {\isachardoublequoteopen}select\isactrlsub B\isactrlsub r\isactrlsub a\isactrlsub k\isactrlsub e\isactrlsub P\isactrlsub a\isactrlsub d{\isasymI}{\isasymD}\ f\ {\isasymequiv}\ {\isacharparenleft}{\kern0pt}{\isasymlambda}\ X{\isacharcolon}{\kern0pt}{\isacharcolon}{\kern0pt}{\isasymT}\isactrlsub B\isactrlsub r\isactrlsub a\isactrlsub k\isactrlsub e\isactrlsub P\isactrlsub a\isactrlsub d{\isachardot}{\kern0pt}\isanewline}%
\SNIP{definition:selectBrakePad---3}{%
\ \ \ \ \ \ case\ X\ of\isanewline}%
\SNIP{definition:selectBrakePad---4}{%
\ \ \ \ \ \ \ \ {\isacharparenleft}{\kern0pt}mk\isactrlsub B\isactrlsub r\isactrlsub a\isactrlsub k\isactrlsub e\isactrlsub P\isactrlsub a\isactrlsub d\ {\isacharparenleft}{\kern0pt}{\isacharunderscore}{\kern0pt}{\isacharcolon}{\kern0pt}{\isacharcolon}{\kern0pt}oid{\isacharparenright}{\kern0pt}\ {\isacharunderscore}{\kern0pt}\ {\isacharunderscore}{\kern0pt}\ {\isacharunderscore}{\kern0pt}\ {\isasymbottom}\ {\isacharunderscore}{\kern0pt}\ {\isacharunderscore}{\kern0pt}\ {\isacharunderscore}{\kern0pt}\ {\isacharunderscore}{\kern0pt}{\isacharparenright}{\kern0pt}\ \ \ {\isasymRightarrow}\ null\ {\isacharbar}{\kern0pt}\isanewline}%
\SNIP{definition:selectBrakePad---5}{%
\ \ \ \ \ \ \ \ {\isacharparenleft}{\kern0pt}mk\isactrlsub B\isactrlsub r\isactrlsub a\isactrlsub k\isactrlsub e\isactrlsub P\isactrlsub a\isactrlsub d\ {\isacharparenleft}{\kern0pt}{\isacharunderscore}{\kern0pt}{\isacharcolon}{\kern0pt}{\isacharcolon}{\kern0pt}oid{\isacharparenright}{\kern0pt}\ {\isacharunderscore}{\kern0pt}\ {\isacharunderscore}{\kern0pt}\ {\isacharunderscore}{\kern0pt}\ {\isasymlfloor}mb{\isacharcolon}{\kern0pt}{\isacharcolon}{\kern0pt}string{\isasymrfloor}\ {\isacharunderscore}{\kern0pt}\ {\isacharunderscore}{\kern0pt}\ {\isacharunderscore}{\kern0pt}\ {\isacharunderscore}{\kern0pt}{\isacharparenright}{\kern0pt}\ {\isasymRightarrow}\isanewline}%
\SNIP{definition:selectBrakePad---6}{%
\ \ \ \ \ \ \ \ \ \ f\ {\isacharparenleft}{\kern0pt}{\isasymlambda}\ {\isacharparenleft}{\kern0pt}x{\isacharcolon}{\kern0pt}{\isacharcolon}{\kern0pt}{\isacharprime}{\kern0pt}{\isasymalpha}{\isacharparenright}{\kern0pt}\ {\isacharparenleft}{\kern0pt}{\isacharunderscore}{\kern0pt}{\isacharcolon}{\kern0pt}{\isacharcolon}{\kern0pt}{\isacharprime}{\kern0pt}{\isasymbeta}{\isacharparenright}{\kern0pt}{\isachardot}{\kern0pt}\ {\isasymlfloor}{\isasymlfloor}x{\isasymrfloor}{\isasymrfloor}{\isacharparenright}{\kern0pt}\ mb{\isacharparenright}{\kern0pt}{\isachardoublequoteclose}}%
\SNIP{definition:selectBrakePad------------0}{%
\setisabellecontext{Brake{\isacharunderscore}{\kern0pt}System}%
\isakeywordONE{definition}\isamarkupfalse%
\ select\isactrlsub B\isactrlsub r\isactrlsub a\isactrlsub k\isactrlsub e\isactrlsub P\isactrlsub a\isactrlsub d{\isasymW}{\isasymE}{\isasymA}{\isasymR}{\isasymW}{\isasymA}{\isasymR}{\isasymN}{\isasymI}{\isasymN}{\isasymG}\ {\isacharcolon}{\kern0pt}{\isacharcolon}{\kern0pt}\ {\isachardoublequoteopen}{\isacharparenleft}{\kern0pt}{\isacharparenleft}{\kern0pt}{\isacharprime}{\kern0pt}{\isasymalpha}\ {\isasymRightarrow}\ {\isacharprime}{\kern0pt}{\isasymbeta}\ {\isasymRightarrow}\ {\isasymlangle}{\isasymlangle}{\isacharprime}{\kern0pt}{\isasymalpha}{\isasymrangle}\isactrlsub {\isasymbottom}{\isasymrangle}\isactrlsub {\isasymbottom}{\isacharparenright}{\kern0pt}\ {\isasymRightarrow}\isanewline}%
\SNIP{definition:selectBrakePad------------1}{%
\ \ \ \ \ \ \ \ \ \ \ \ \ \ \ \ \ \ \ \ \ \ \ \ \ \ \ \ \ \ \ \ \ \ \ \ \ \ \ \ \ \ \ \ \ \ \ \ bool\ {\isasymRightarrow}\ {\isacharprime}{\kern0pt}a{\isacharcolon}{\kern0pt}{\isacharcolon}{\kern0pt}null{\isacharparenright}{\kern0pt}\ {\isasymRightarrow}\isanewline}%
\SNIP{definition:selectBrakePad------------2}{%
\ \ \ \ \ \ \ \ \ \ \ \ \ \ \ \ \ \ \ \ \ \ \ \ \ \ \ \ \ \ \ \ \ \ \ \ \ \ \ \ \ \ \ \ \ \ {\isasymT}\isactrlsub B\isactrlsub r\isactrlsub a\isactrlsub k\isactrlsub e\isactrlsub P\isactrlsub a\isactrlsub d\ {\isasymRightarrow}\ {\isacharprime}{\kern0pt}a{\isachardoublequoteclose}\ \isakeywordTWO{where}\isanewline}%
\SNIP{definition:selectBrakePad------------3}{%
\ \ {\isachardoublequoteopen}select\isactrlsub B\isactrlsub r\isactrlsub a\isactrlsub k\isactrlsub e\isactrlsub P\isactrlsub a\isactrlsub d{\isasymW}{\isasymE}{\isasymA}{\isasymR}{\isasymW}{\isasymA}{\isasymR}{\isasymN}{\isasymI}{\isasymN}{\isasymG}\ f\ {\isasymequiv}\ {\isacharparenleft}{\kern0pt}{\isasymlambda}\ X{\isacharcolon}{\kern0pt}{\isacharcolon}{\kern0pt}{\isasymT}\isactrlsub B\isactrlsub r\isactrlsub a\isactrlsub k\isactrlsub e\isactrlsub P\isactrlsub a\isactrlsub d{\isachardot}{\kern0pt}\isanewline}%
\SNIP{definition:selectBrakePad------------4}{%
\ \ \ \ \ \ case\ X\ of\isanewline}%
\SNIP{definition:selectBrakePad------------5}{%
\ \ \ \ \ \ \ \ {\isacharparenleft}{\kern0pt}mk\isactrlsub B\isactrlsub r\isactrlsub a\isactrlsub k\isactrlsub e\isactrlsub P\isactrlsub a\isactrlsub d\ {\isacharparenleft}{\kern0pt}{\isacharunderscore}{\kern0pt}{\isacharcolon}{\kern0pt}{\isacharcolon}{\kern0pt}oid{\isacharparenright}{\kern0pt}\ {\isacharunderscore}{\kern0pt}\ {\isacharunderscore}{\kern0pt}\ {\isacharunderscore}{\kern0pt}\ {\isacharunderscore}{\kern0pt}\ {\isasymbottom}\ {\isacharunderscore}{\kern0pt}\ {\isacharunderscore}{\kern0pt}\ {\isacharunderscore}{\kern0pt}{\isacharparenright}{\kern0pt}\ \ \ {\isasymRightarrow}\ null\ {\isacharbar}{\kern0pt}\isanewline}%
\SNIP{definition:selectBrakePad------------6}{%
\ \ \ \ \ \ \ \ {\isacharparenleft}{\kern0pt}mk\isactrlsub B\isactrlsub r\isactrlsub a\isactrlsub k\isactrlsub e\isactrlsub P\isactrlsub a\isactrlsub d\ {\isacharparenleft}{\kern0pt}{\isacharunderscore}{\kern0pt}{\isacharcolon}{\kern0pt}{\isacharcolon}{\kern0pt}oid{\isacharparenright}{\kern0pt}\ {\isacharunderscore}{\kern0pt}\ {\isacharunderscore}{\kern0pt}\ {\isacharunderscore}{\kern0pt}\ {\isacharunderscore}{\kern0pt}\ {\isasymlfloor}mb{\isacharcolon}{\kern0pt}{\isacharcolon}{\kern0pt}bool{\isasymrfloor}\ {\isacharunderscore}{\kern0pt}\ {\isacharunderscore}{\kern0pt}\ {\isacharunderscore}{\kern0pt}{\isacharparenright}{\kern0pt}\ {\isasymRightarrow}\isanewline}%
\SNIP{definition:selectBrakePad------------7}{%
\ \ \ \ \ \ \ \ \ \ f\ {\isacharparenleft}{\kern0pt}{\isasymlambda}\ {\isacharparenleft}{\kern0pt}x{\isacharcolon}{\kern0pt}{\isacharcolon}{\kern0pt}{\isacharprime}{\kern0pt}{\isasymalpha}{\isacharparenright}{\kern0pt}\ {\isacharparenleft}{\kern0pt}{\isacharunderscore}{\kern0pt}{\isacharcolon}{\kern0pt}{\isacharcolon}{\kern0pt}{\isacharprime}{\kern0pt}{\isasymbeta}{\isacharparenright}{\kern0pt}{\isachardot}{\kern0pt}\ {\isasymlfloor}{\isasymlfloor}x{\isasymrfloor}{\isasymrfloor}{\isacharparenright}{\kern0pt}\ mb{\isacharparenright}{\kern0pt}{\isachardoublequoteclose}}%
\SNIP{definition:selectBrakePad-----------0}{%
\setisabellecontext{Brake{\isacharunderscore}{\kern0pt}System}%
\isakeywordONE{definition}\isamarkupfalse%
\ select\isactrlsub B\isactrlsub r\isactrlsub a\isactrlsub k\isactrlsub e\isactrlsub P\isactrlsub a\isactrlsub d{\isasymH}{\isasymE}{\isasymI}{\isasymG}{\isasymH}{\isasymT}{\isasymI}{\isasymN}{\isasymM}{\isasymM}\ {\isacharcolon}{\kern0pt}{\isacharcolon}{\kern0pt}\ {\isachardoublequoteopen}{\isacharparenleft}{\kern0pt}{\isacharparenleft}{\kern0pt}{\isacharprime}{\kern0pt}{\isasymalpha}\ {\isasymRightarrow}\ {\isacharprime}{\kern0pt}{\isasymbeta}\ {\isasymRightarrow}\ {\isasymlangle}{\isasymlangle}{\isacharprime}{\kern0pt}{\isasymalpha}{\isasymrangle}\isactrlsub {\isasymbottom}{\isasymrangle}\isactrlsub {\isasymbottom}{\isacharparenright}{\kern0pt}\ {\isasymRightarrow}\isanewline}%
\SNIP{definition:selectBrakePad-----------1}{%
\ \ \ \ \ \ \ \ \ \ \ \ \ \ \ \ \ \ \ \ \ \ \ \ \ \ \ \ \ \ \ \ \ \ \ \ \ \ \ \ \ \ \ \ \ \ int\ {\isasymRightarrow}\ {\isacharprime}{\kern0pt}a{\isacharcolon}{\kern0pt}{\isacharcolon}{\kern0pt}null{\isacharparenright}{\kern0pt}\ {\isasymRightarrow}\isanewline}%
\SNIP{definition:selectBrakePad-----------2}{%
\ \ \ \ \ \ \ \ \ \ \ \ \ \ \ \ \ \ \ \ \ \ \ \ \ \ \ \ \ \ \ \ \ \ \ \ \ \ \ \ \ \ \ \ {\isasymT}\isactrlsub B\isactrlsub r\isactrlsub a\isactrlsub k\isactrlsub e\isactrlsub P\isactrlsub a\isactrlsub d\ {\isasymRightarrow}\ {\isacharprime}{\kern0pt}a{\isachardoublequoteclose}\ \isakeywordTWO{where}\isanewline}%
\SNIP{definition:selectBrakePad-----------3}{%
\ \ {\isachardoublequoteopen}select\isactrlsub B\isactrlsub r\isactrlsub a\isactrlsub k\isactrlsub e\isactrlsub P\isactrlsub a\isactrlsub d{\isasymH}{\isasymE}{\isasymI}{\isasymG}{\isasymH}{\isasymT}{\isasymI}{\isasymN}{\isasymM}{\isasymM}\ f\ {\isasymequiv}\ {\isacharparenleft}{\kern0pt}{\isasymlambda}\ X{\isacharcolon}{\kern0pt}{\isacharcolon}{\kern0pt}{\isasymT}\isactrlsub B\isactrlsub r\isactrlsub a\isactrlsub k\isactrlsub e\isactrlsub P\isactrlsub a\isactrlsub d{\isachardot}{\kern0pt}\isanewline}%
\SNIP{definition:selectBrakePad-----------4}{%
\ \ \ \ \ \ case\ X\ of\isanewline}%
\SNIP{definition:selectBrakePad-----------5}{%
\ \ \ \ \ \ \ \ {\isacharparenleft}{\kern0pt}mk\isactrlsub B\isactrlsub r\isactrlsub a\isactrlsub k\isactrlsub e\isactrlsub P\isactrlsub a\isactrlsub d\ {\isacharparenleft}{\kern0pt}{\isacharunderscore}{\kern0pt}{\isacharcolon}{\kern0pt}{\isacharcolon}{\kern0pt}oid{\isacharparenright}{\kern0pt}\ {\isacharunderscore}{\kern0pt}\ {\isacharunderscore}{\kern0pt}\ {\isacharunderscore}{\kern0pt}\ {\isacharunderscore}{\kern0pt}\ {\isacharunderscore}{\kern0pt}\ {\isasymbottom}\ {\isacharunderscore}{\kern0pt}\ {\isacharunderscore}{\kern0pt}{\isacharparenright}{\kern0pt}\ \ \ {\isasymRightarrow}\ null\ {\isacharbar}{\kern0pt}\isanewline}%
\SNIP{definition:selectBrakePad-----------6}{%
\ \ \ \ \ \ \ \ {\isacharparenleft}{\kern0pt}mk\isactrlsub B\isactrlsub r\isactrlsub a\isactrlsub k\isactrlsub e\isactrlsub P\isactrlsub a\isactrlsub d\ {\isacharparenleft}{\kern0pt}{\isacharunderscore}{\kern0pt}{\isacharcolon}{\kern0pt}{\isacharcolon}{\kern0pt}oid{\isacharparenright}{\kern0pt}\ {\isacharunderscore}{\kern0pt}\ {\isacharunderscore}{\kern0pt}\ {\isacharunderscore}{\kern0pt}\ {\isacharunderscore}{\kern0pt}\ {\isacharunderscore}{\kern0pt}\ {\isasymlfloor}mb{\isacharcolon}{\kern0pt}{\isacharcolon}{\kern0pt}int{\isasymrfloor}\ {\isacharunderscore}{\kern0pt}\ {\isacharunderscore}{\kern0pt}{\isacharparenright}{\kern0pt}\ {\isasymRightarrow}\isanewline}%
\SNIP{definition:selectBrakePad-----------7}{%
\ \ \ \ \ \ \ \ \ \ f\ {\isacharparenleft}{\kern0pt}{\isasymlambda}\ {\isacharparenleft}{\kern0pt}x{\isacharcolon}{\kern0pt}{\isacharcolon}{\kern0pt}{\isacharprime}{\kern0pt}{\isasymalpha}{\isacharparenright}{\kern0pt}\ {\isacharparenleft}{\kern0pt}{\isacharunderscore}{\kern0pt}{\isacharcolon}{\kern0pt}{\isacharcolon}{\kern0pt}{\isacharprime}{\kern0pt}{\isasymbeta}{\isacharparenright}{\kern0pt}{\isachardot}{\kern0pt}\ {\isasymlfloor}{\isasymlfloor}x{\isasymrfloor}{\isasymrfloor}{\isacharparenright}{\kern0pt}\ mb{\isacharparenright}{\kern0pt}{\isachardoublequoteclose}}%
\SNIP{definition:selectBrakePad-----------0}{%
\setisabellecontext{Brake{\isacharunderscore}{\kern0pt}System}%
\isakeywordONE{definition}\isamarkupfalse%
\ select\isactrlsub B\isactrlsub r\isactrlsub a\isactrlsub k\isactrlsub e\isactrlsub P\isactrlsub a\isactrlsub d{\isasymW}{\isasymI}{\isasymD}{\isasymT}{\isasymH}{\isasymT}{\isasymI}{\isasymN}{\isasymM}{\isasymM}\ {\isacharcolon}{\kern0pt}{\isacharcolon}{\kern0pt}\ {\isachardoublequoteopen}{\isacharparenleft}{\kern0pt}{\isacharparenleft}{\kern0pt}{\isacharprime}{\kern0pt}{\isasymalpha}\ {\isasymRightarrow}\ {\isacharprime}{\kern0pt}{\isasymbeta}\ {\isasymRightarrow}\ {\isasymlangle}{\isasymlangle}{\isacharprime}{\kern0pt}{\isasymalpha}{\isasymrangle}\isactrlsub {\isasymbottom}{\isasymrangle}\isactrlsub {\isasymbottom}{\isacharparenright}{\kern0pt}\ {\isasymRightarrow}\isanewline}%
\SNIP{definition:selectBrakePad-----------1}{%
\ \ \ \ \ \ \ \ \ \ \ \ \ \ \ \ \ \ \ \ \ \ \ \ \ \ \ \ \ \ \ \ \ \ \ \ \ \ \ \ \ \ \ \ \ \ \ \ int\ {\isasymRightarrow}\ {\isacharprime}{\kern0pt}a{\isacharcolon}{\kern0pt}{\isacharcolon}{\kern0pt}null{\isacharparenright}{\kern0pt}\ {\isasymRightarrow}\isanewline}%
\SNIP{definition:selectBrakePad-----------2}{%
\ \ \ \ \ \ \ \ \ \ \ \ \ \ \ \ \ \ \ \ \ \ \ \ \ \ \ \ \ \ \ \ \ \ \ \ \ \ \ \ \ \ \ \ \ \ {\isasymT}\isactrlsub B\isactrlsub r\isactrlsub a\isactrlsub k\isactrlsub e\isactrlsub P\isactrlsub a\isactrlsub d\ {\isasymRightarrow}\ {\isacharprime}{\kern0pt}a{\isachardoublequoteclose}\ \isakeywordTWO{where}\isanewline}%
\SNIP{definition:selectBrakePad-----------3}{%
\ \ {\isachardoublequoteopen}select\isactrlsub B\isactrlsub r\isactrlsub a\isactrlsub k\isactrlsub e\isactrlsub P\isactrlsub a\isactrlsub d{\isasymW}{\isasymI}{\isasymD}{\isasymT}{\isasymH}{\isasymT}{\isasymI}{\isasymN}{\isasymM}{\isasymM}\ f\ {\isasymequiv}\ {\isacharparenleft}{\kern0pt}{\isasymlambda}\ X{\isacharcolon}{\kern0pt}{\isacharcolon}{\kern0pt}{\isasymT}\isactrlsub B\isactrlsub r\isactrlsub a\isactrlsub k\isactrlsub e\isactrlsub P\isactrlsub a\isactrlsub d{\isachardot}{\kern0pt}\isanewline}%
\SNIP{definition:selectBrakePad-----------4}{%
\ \ \ \ \ \ case\ X\ of\isanewline}%
\SNIP{definition:selectBrakePad-----------5}{%
\ \ \ \ \ \ \ \ {\isacharparenleft}{\kern0pt}mk\isactrlsub B\isactrlsub r\isactrlsub a\isactrlsub k\isactrlsub e\isactrlsub P\isactrlsub a\isactrlsub d\ {\isacharparenleft}{\kern0pt}{\isacharunderscore}{\kern0pt}{\isacharcolon}{\kern0pt}{\isacharcolon}{\kern0pt}oid{\isacharparenright}{\kern0pt}\ {\isacharunderscore}{\kern0pt}\ {\isacharunderscore}{\kern0pt}\ {\isacharunderscore}{\kern0pt}\ {\isacharunderscore}{\kern0pt}\ {\isacharunderscore}{\kern0pt}\ {\isacharunderscore}{\kern0pt}\ {\isasymbottom}\ {\isacharunderscore}{\kern0pt}{\isacharparenright}{\kern0pt}\ \ \ {\isasymRightarrow}\ null\ {\isacharbar}{\kern0pt}\isanewline}%
\SNIP{definition:selectBrakePad-----------6}{%
\ \ \ \ \ \ \ \ {\isacharparenleft}{\kern0pt}mk\isactrlsub B\isactrlsub r\isactrlsub a\isactrlsub k\isactrlsub e\isactrlsub P\isactrlsub a\isactrlsub d\ {\isacharparenleft}{\kern0pt}{\isacharunderscore}{\kern0pt}{\isacharcolon}{\kern0pt}{\isacharcolon}{\kern0pt}oid{\isacharparenright}{\kern0pt}\ {\isacharunderscore}{\kern0pt}\ {\isacharunderscore}{\kern0pt}\ {\isacharunderscore}{\kern0pt}\ {\isacharunderscore}{\kern0pt}\ {\isacharunderscore}{\kern0pt}\ {\isacharunderscore}{\kern0pt}\ {\isasymlfloor}mb{\isacharcolon}{\kern0pt}{\isacharcolon}{\kern0pt}int{\isasymrfloor}\ {\isacharunderscore}{\kern0pt}{\isacharparenright}{\kern0pt}\ {\isasymRightarrow}\isanewline}%
\SNIP{definition:selectBrakePad-----------7}{%
\ \ \ \ \ \ \ \ \ \ f\ {\isacharparenleft}{\kern0pt}{\isasymlambda}\ {\isacharparenleft}{\kern0pt}x{\isacharcolon}{\kern0pt}{\isacharcolon}{\kern0pt}{\isacharprime}{\kern0pt}{\isasymalpha}{\isacharparenright}{\kern0pt}\ {\isacharparenleft}{\kern0pt}{\isacharunderscore}{\kern0pt}{\isacharcolon}{\kern0pt}{\isacharcolon}{\kern0pt}{\isacharprime}{\kern0pt}{\isasymbeta}{\isacharparenright}{\kern0pt}{\isachardot}{\kern0pt}\ {\isasymlfloor}{\isasymlfloor}x{\isasymrfloor}{\isasymrfloor}{\isacharparenright}{\kern0pt}\ mb{\isacharparenright}{\kern0pt}{\isachardoublequoteclose}}%
\SNIP{definition:selectBrakePad--------------0}{%
\setisabellecontext{Brake{\isacharunderscore}{\kern0pt}System}%
\isakeywordONE{definition}\isamarkupfalse%
\ select\isactrlsub B\isactrlsub r\isactrlsub a\isactrlsub k\isactrlsub e\isactrlsub P\isactrlsub a\isactrlsub d{\isasymT}{\isasymH}{\isasymI}{\isasymC}{\isasymK}{\isasymN}{\isasymE}{\isasymS}{\isasymS}{\isasymI}{\isasymN}{\isasymM}{\isasymM}\ {\isacharcolon}{\kern0pt}{\isacharcolon}{\kern0pt}\ {\isachardoublequoteopen}{\isacharparenleft}{\kern0pt}{\isacharparenleft}{\kern0pt}{\isacharprime}{\kern0pt}{\isasymalpha}\ {\isasymRightarrow}\ {\isacharprime}{\kern0pt}{\isasymbeta}\ {\isasymRightarrow}\ {\isasymlangle}{\isasymlangle}{\isacharprime}{\kern0pt}{\isasymalpha}{\isasymrangle}\isactrlsub {\isasymbottom}{\isasymrangle}\isactrlsub {\isasymbottom}{\isacharparenright}{\kern0pt}\ {\isasymRightarrow}\isanewline}%
\SNIP{definition:selectBrakePad--------------1}{%
\ \ \ \ \ \ \ \ \ \ \ \ \ \ \ \ \ \ \ \ \ \ \ \ \ \ \ \ \ \ \ \ \ \ \ \ \ \ \ \ \ \ \ \ \ \ \ \ \ \ int\ {\isasymRightarrow}\ {\isacharprime}{\kern0pt}a{\isacharcolon}{\kern0pt}{\isacharcolon}{\kern0pt}null{\isacharparenright}{\kern0pt}\ {\isasymRightarrow}\isanewline}%
\SNIP{definition:selectBrakePad--------------2}{%
\ \ \ \ \ \ \ \ \ \ \ \ \ \ \ \ \ \ \ \ \ \ \ \ \ \ \ \ \ \ \ \ \ \ \ \ \ \ \ \ \ \ \ \ \ \ \ \ {\isasymT}\isactrlsub B\isactrlsub r\isactrlsub a\isactrlsub k\isactrlsub e\isactrlsub P\isactrlsub a\isactrlsub d\ {\isasymRightarrow}\ {\isacharprime}{\kern0pt}a{\isachardoublequoteclose}\ \isakeywordTWO{where}\isanewline}%
\SNIP{definition:selectBrakePad--------------3}{%
\ \ {\isachardoublequoteopen}select\isactrlsub B\isactrlsub r\isactrlsub a\isactrlsub k\isactrlsub e\isactrlsub P\isactrlsub a\isactrlsub d{\isasymT}{\isasymH}{\isasymI}{\isasymC}{\isasymK}{\isasymN}{\isasymE}{\isasymS}{\isasymS}{\isasymI}{\isasymN}{\isasymM}{\isasymM}\ f\ {\isasymequiv}\ {\isacharparenleft}{\kern0pt}{\isasymlambda}\ X{\isacharcolon}{\kern0pt}{\isacharcolon}{\kern0pt}{\isasymT}\isactrlsub B\isactrlsub r\isactrlsub a\isactrlsub k\isactrlsub e\isactrlsub P\isactrlsub a\isactrlsub d{\isachardot}{\kern0pt}\isanewline}%
\SNIP{definition:selectBrakePad--------------4}{%
\ \ \ \ \ \ case\ X\ of\isanewline}%
\SNIP{definition:selectBrakePad--------------5}{%
\ \ \ \ \ \ \ \ {\isacharparenleft}{\kern0pt}mk\isactrlsub B\isactrlsub r\isactrlsub a\isactrlsub k\isactrlsub e\isactrlsub P\isactrlsub a\isactrlsub d\ {\isacharparenleft}{\kern0pt}{\isacharunderscore}{\kern0pt}{\isacharcolon}{\kern0pt}{\isacharcolon}{\kern0pt}oid{\isacharparenright}{\kern0pt}\ {\isacharunderscore}{\kern0pt}\ {\isacharunderscore}{\kern0pt}\ {\isacharunderscore}{\kern0pt}\ {\isacharunderscore}{\kern0pt}\ {\isacharunderscore}{\kern0pt}\ {\isacharunderscore}{\kern0pt}\ {\isacharunderscore}{\kern0pt}\ {\isasymbottom}{\isacharparenright}{\kern0pt}\ \ \ {\isasymRightarrow}\ null\ {\isacharbar}{\kern0pt}\isanewline}%
\SNIP{definition:selectBrakePad--------------6}{%
\ \ \ \ \ \ \ \ {\isacharparenleft}{\kern0pt}mk\isactrlsub B\isactrlsub r\isactrlsub a\isactrlsub k\isactrlsub e\isactrlsub P\isactrlsub a\isactrlsub d\ {\isacharparenleft}{\kern0pt}{\isacharunderscore}{\kern0pt}{\isacharcolon}{\kern0pt}{\isacharcolon}{\kern0pt}oid{\isacharparenright}{\kern0pt}\ {\isacharunderscore}{\kern0pt}\ {\isacharunderscore}{\kern0pt}\ {\isacharunderscore}{\kern0pt}\ {\isacharunderscore}{\kern0pt}\ {\isacharunderscore}{\kern0pt}\ {\isacharunderscore}{\kern0pt}\ {\isacharunderscore}{\kern0pt}\ {\isasymlfloor}mb{\isacharcolon}{\kern0pt}{\isacharcolon}{\kern0pt}int{\isasymrfloor}{\isacharparenright}{\kern0pt}\ {\isasymRightarrow}\isanewline}%
\SNIP{definition:selectBrakePad--------------7}{%
\ \ \ \ \ \ \ \ \ \ f\ {\isacharparenleft}{\kern0pt}{\isasymlambda}\ {\isacharparenleft}{\kern0pt}x{\isacharcolon}{\kern0pt}{\isacharcolon}{\kern0pt}{\isacharprime}{\kern0pt}{\isasymalpha}{\isacharparenright}{\kern0pt}\ {\isacharparenleft}{\kern0pt}{\isacharunderscore}{\kern0pt}{\isacharcolon}{\kern0pt}{\isacharcolon}{\kern0pt}{\isacharprime}{\kern0pt}{\isasymbeta}{\isacharparenright}{\kern0pt}{\isachardot}{\kern0pt}\ {\isasymlfloor}{\isasymlfloor}x{\isasymrfloor}{\isasymrfloor}{\isacharparenright}{\kern0pt}\ mb{\isacharparenright}{\kern0pt}{\isachardoublequoteclose}}%
\SNIP{definition:selectBrakeCaliper------------------0}{%
\setisabellecontext{Brake{\isacharunderscore}{\kern0pt}System}%
\isakeywordONE{definition}\isamarkupfalse%
\ select\isactrlsub B\isactrlsub r\isactrlsub a\isactrlsub k\isactrlsub e\isactrlsub C\isactrlsub a\isactrlsub l\isactrlsub i\isactrlsub p\isactrlsub e\isactrlsub r{\isasymS}{\isasymP}{\isasymE}{\isasymC}{\isasymI}{\isasymF}{\isasymI}{\isasymC}{\isasymA}{\isasymT}{\isasymI}{\isasymO}{\isasymN}{\isasymT}{\isasymY}{\isasymP}{\isasymE}\ {\isacharcolon}{\kern0pt}{\isacharcolon}{\kern0pt}\ {\isachardoublequoteopen}{\isacharparenleft}{\kern0pt}{\isacharparenleft}{\kern0pt}{\isacharprime}{\kern0pt}{\isasymalpha}\ {\isasymRightarrow}\ {\isacharprime}{\kern0pt}{\isasymbeta}\ {\isasymRightarrow}\isanewline}%
\SNIP{definition:selectBrakeCaliper------------------1}{%
\ \ \ \ \ \ \ \ \ \ \ \ \ \ \ \ \ \ \ \ \ \ \ \ \ \ \ \ \ \ \ \ \ \ \ \ \ \ \ \ \ \ \ \ \ \ \ \ \ \ \ \ \ \ \ \ \ \ {\isasymlangle}{\isasymlangle}{\isacharprime}{\kern0pt}{\isasymalpha}{\isasymrangle}\isactrlsub {\isasymbottom}{\isasymrangle}\isactrlsub {\isasymbottom}{\isacharparenright}{\kern0pt}\ {\isasymRightarrow}\isanewline}%
\SNIP{definition:selectBrakeCaliper------------------2}{%
\ \ \ \ \ \ \ \ \ \ \ \ \ \ \ \ \ \ \ \ \ \ \ \ \ \ \ \ \ \ \ \ \ \ \ \ \ \ \ \ \ \ \ \ \ \ \ \ \ \ \ \ \ \ \ \ string\ {\isasymRightarrow}\ {\isacharprime}{\kern0pt}a{\isacharcolon}{\kern0pt}{\isacharcolon}{\kern0pt}null{\isacharparenright}{\kern0pt}\ {\isasymRightarrow}\isanewline}%
\SNIP{definition:selectBrakeCaliper------------------3}{%
\ \ \ \ \ \ \ \ \ \ \ \ \ \ \ \ \ \ \ \ \ \ \ \ \ \ \ \ \ \ \ \ \ \ \ \ \ \ \ \ \ \ \ \ \ \ \ \ \ \ \ \ \ \ {\isasymT}\isactrlsub B\isactrlsub r\isactrlsub a\isactrlsub k\isactrlsub e\isactrlsub C\isactrlsub a\isactrlsub l\isactrlsub i\isactrlsub p\isactrlsub e\isactrlsub r\ {\isasymRightarrow}\ {\isacharprime}{\kern0pt}a{\isachardoublequoteclose}\ \isakeywordTWO{where}\isanewline}%
\SNIP{definition:selectBrakeCaliper------------------4}{%
\ \ {\isachardoublequoteopen}select\isactrlsub B\isactrlsub r\isactrlsub a\isactrlsub k\isactrlsub e\isactrlsub C\isactrlsub a\isactrlsub l\isactrlsub i\isactrlsub p\isactrlsub e\isactrlsub r{\isasymS}{\isasymP}{\isasymE}{\isasymC}{\isasymI}{\isasymF}{\isasymI}{\isasymC}{\isasymA}{\isasymT}{\isasymI}{\isasymO}{\isasymN}{\isasymT}{\isasymY}{\isasymP}{\isasymE}\ f\ {\isasymequiv}\ {\isacharparenleft}{\kern0pt}{\isasymlambda}\ X{\isacharcolon}{\kern0pt}{\isacharcolon}{\kern0pt}{\isasymT}\isactrlsub B\isactrlsub r\isactrlsub a\isactrlsub k\isactrlsub e\isactrlsub C\isactrlsub a\isactrlsub l\isactrlsub i\isactrlsub p\isactrlsub e\isactrlsub r{\isachardot}{\kern0pt}\isanewline}%
\SNIP{definition:selectBrakeCaliper------------------5}{%
\ \ \ \ \ \ case\ X\ of\isanewline}%
\SNIP{definition:selectBrakeCaliper------------------6}{%
\ \ \ \ \ \ \ \ {\isacharparenleft}{\kern0pt}mk\isactrlsub B\isactrlsub r\isactrlsub a\isactrlsub k\isactrlsub e\isactrlsub C\isactrlsub a\isactrlsub l\isactrlsub i\isactrlsub p\isactrlsub e\isactrlsub r\ {\isacharparenleft}{\kern0pt}{\isacharunderscore}{\kern0pt}{\isacharcolon}{\kern0pt}{\isacharcolon}{\kern0pt}oid{\isacharparenright}{\kern0pt}\ {\isasymbottom}\ {\isacharunderscore}{\kern0pt}\ {\isacharunderscore}{\kern0pt}\ {\isacharunderscore}{\kern0pt}\ {\isacharunderscore}{\kern0pt}\ {\isacharunderscore}{\kern0pt}{\isacharparenright}{\kern0pt}\ \ \ {\isasymRightarrow}\ null\ {\isacharbar}{\kern0pt}\isanewline}%
\SNIP{definition:selectBrakeCaliper------------------7}{%
\ \ \ \ \ \ \ \ {\isacharparenleft}{\kern0pt}mk\isactrlsub B\isactrlsub r\isactrlsub a\isactrlsub k\isactrlsub e\isactrlsub C\isactrlsub a\isactrlsub l\isactrlsub i\isactrlsub p\isactrlsub e\isactrlsub r\ {\isacharparenleft}{\kern0pt}{\isacharunderscore}{\kern0pt}{\isacharcolon}{\kern0pt}{\isacharcolon}{\kern0pt}oid{\isacharparenright}{\kern0pt}\ {\isasymlfloor}mb{\isacharcolon}{\kern0pt}{\isacharcolon}{\kern0pt}string{\isasymrfloor}\ {\isacharunderscore}{\kern0pt}\ {\isacharunderscore}{\kern0pt}\ {\isacharunderscore}{\kern0pt}\ {\isacharunderscore}{\kern0pt}\ {\isacharunderscore}{\kern0pt}{\isacharparenright}{\kern0pt}\ {\isasymRightarrow}\isanewline}%
\SNIP{definition:selectBrakeCaliper------------------8}{%
\ \ \ \ \ \ \ \ \ \ f\ {\isacharparenleft}{\kern0pt}{\isasymlambda}\ {\isacharparenleft}{\kern0pt}x{\isacharcolon}{\kern0pt}{\isacharcolon}{\kern0pt}{\isacharprime}{\kern0pt}{\isasymalpha}{\isacharparenright}{\kern0pt}\ {\isacharparenleft}{\kern0pt}{\isacharunderscore}{\kern0pt}{\isacharcolon}{\kern0pt}{\isacharcolon}{\kern0pt}{\isacharprime}{\kern0pt}{\isasymbeta}{\isacharparenright}{\kern0pt}{\isachardot}{\kern0pt}\ {\isasymlfloor}{\isasymlfloor}x{\isasymrfloor}{\isasymrfloor}{\isacharparenright}{\kern0pt}\ mb{\isacharparenright}{\kern0pt}{\isachardoublequoteclose}}%
\SNIP{definition:selectBrakeCaliper-----------0}{%
\setisabellecontext{Brake{\isacharunderscore}{\kern0pt}System}%
\isakeywordONE{definition}\isamarkupfalse%
\ select\isactrlsub B\isactrlsub r\isactrlsub a\isactrlsub k\isactrlsub e\isactrlsub C\isactrlsub a\isactrlsub l\isactrlsub i\isactrlsub p\isactrlsub e\isactrlsub r{\isasymO}{\isasymE}{\isasymM}{\isacharunderscore}{\kern0pt}{\isasymN}{\isasymU}{\isasymM}{\isasymB}{\isasymE}{\isasymR}\ {\isacharcolon}{\kern0pt}{\isacharcolon}{\kern0pt}\ {\isachardoublequoteopen}{\isacharparenleft}{\kern0pt}{\isacharparenleft}{\kern0pt}{\isacharprime}{\kern0pt}{\isasymalpha}\ {\isasymRightarrow}\ {\isacharprime}{\kern0pt}{\isasymbeta}\ {\isasymRightarrow}\ {\isasymlangle}{\isasymlangle}{\isacharprime}{\kern0pt}{\isasymalpha}{\isasymrangle}\isactrlsub {\isasymbottom}{\isasymrangle}\isactrlsub {\isasymbottom}{\isacharparenright}{\kern0pt}\ {\isasymRightarrow}\isanewline}%
\SNIP{definition:selectBrakeCaliper-----------1}{%
\ \ \ \ \ \ \ \ \ \ \ \ \ \ \ \ \ \ \ \ \ \ \ \ \ \ \ \ \ \ \ \ \ \ \ \ \ \ \ \ \ \ \ \ \ \ \ \ \ \ int\ {\isasymRightarrow}\ {\isacharprime}{\kern0pt}a{\isacharcolon}{\kern0pt}{\isacharcolon}{\kern0pt}null{\isacharparenright}{\kern0pt}\ {\isasymRightarrow}\isanewline}%
\SNIP{definition:selectBrakeCaliper-----------2}{%
\ \ \ \ \ \ \ \ \ \ \ \ \ \ \ \ \ \ \ \ \ \ \ \ \ \ \ \ \ \ \ \ \ \ \ \ \ \ \ \ \ \ \ \ \ \ \ \ {\isasymT}\isactrlsub B\isactrlsub r\isactrlsub a\isactrlsub k\isactrlsub e\isactrlsub C\isactrlsub a\isactrlsub l\isactrlsub i\isactrlsub p\isactrlsub e\isactrlsub r\ {\isasymRightarrow}\ {\isacharprime}{\kern0pt}a{\isachardoublequoteclose}\ \isakeywordTWO{where}\isanewline}%
\SNIP{definition:selectBrakeCaliper-----------3}{%
\ \ {\isachardoublequoteopen}select\isactrlsub B\isactrlsub r\isactrlsub a\isactrlsub k\isactrlsub e\isactrlsub C\isactrlsub a\isactrlsub l\isactrlsub i\isactrlsub p\isactrlsub e\isactrlsub r{\isasymO}{\isasymE}{\isasymM}{\isacharunderscore}{\kern0pt}{\isasymN}{\isasymU}{\isasymM}{\isasymB}{\isasymE}{\isasymR}\ f\ {\isasymequiv}\ {\isacharparenleft}{\kern0pt}{\isasymlambda}\ X{\isacharcolon}{\kern0pt}{\isacharcolon}{\kern0pt}{\isasymT}\isactrlsub B\isactrlsub r\isactrlsub a\isactrlsub k\isactrlsub e\isactrlsub C\isactrlsub a\isactrlsub l\isactrlsub i\isactrlsub p\isactrlsub e\isactrlsub r{\isachardot}{\kern0pt}\isanewline}%
\SNIP{definition:selectBrakeCaliper-----------4}{%
\ \ \ \ \ \ case\ X\ of\isanewline}%
\SNIP{definition:selectBrakeCaliper-----------5}{%
\ \ \ \ \ \ \ \ {\isacharparenleft}{\kern0pt}mk\isactrlsub B\isactrlsub r\isactrlsub a\isactrlsub k\isactrlsub e\isactrlsub C\isactrlsub a\isactrlsub l\isactrlsub i\isactrlsub p\isactrlsub e\isactrlsub r\ {\isacharparenleft}{\kern0pt}{\isacharunderscore}{\kern0pt}{\isacharcolon}{\kern0pt}{\isacharcolon}{\kern0pt}oid{\isacharparenright}{\kern0pt}\ {\isacharunderscore}{\kern0pt}\ {\isasymbottom}\ {\isacharunderscore}{\kern0pt}\ {\isacharunderscore}{\kern0pt}\ {\isacharunderscore}{\kern0pt}\ {\isacharunderscore}{\kern0pt}{\isacharparenright}{\kern0pt}\ \ \ {\isasymRightarrow}\ null\ {\isacharbar}{\kern0pt}\isanewline}%
\SNIP{definition:selectBrakeCaliper-----------6}{%
\ \ \ \ \ \ \ \ {\isacharparenleft}{\kern0pt}mk\isactrlsub B\isactrlsub r\isactrlsub a\isactrlsub k\isactrlsub e\isactrlsub C\isactrlsub a\isactrlsub l\isactrlsub i\isactrlsub p\isactrlsub e\isactrlsub r\ {\isacharparenleft}{\kern0pt}{\isacharunderscore}{\kern0pt}{\isacharcolon}{\kern0pt}{\isacharcolon}{\kern0pt}oid{\isacharparenright}{\kern0pt}\ {\isacharunderscore}{\kern0pt}\ {\isasymlfloor}mb{\isacharcolon}{\kern0pt}{\isacharcolon}{\kern0pt}int{\isasymrfloor}\ {\isacharunderscore}{\kern0pt}\ {\isacharunderscore}{\kern0pt}\ {\isacharunderscore}{\kern0pt}\ {\isacharunderscore}{\kern0pt}{\isacharparenright}{\kern0pt}\ {\isasymRightarrow}\isanewline}%
\SNIP{definition:selectBrakeCaliper-----------7}{%
\ \ \ \ \ \ \ \ \ \ f\ {\isacharparenleft}{\kern0pt}{\isasymlambda}\ {\isacharparenleft}{\kern0pt}x{\isacharcolon}{\kern0pt}{\isacharcolon}{\kern0pt}{\isacharprime}{\kern0pt}{\isasymalpha}{\isacharparenright}{\kern0pt}\ {\isacharparenleft}{\kern0pt}{\isacharunderscore}{\kern0pt}{\isacharcolon}{\kern0pt}{\isacharcolon}{\kern0pt}{\isacharprime}{\kern0pt}{\isasymbeta}{\isacharparenright}{\kern0pt}{\isachardot}{\kern0pt}\ {\isasymlfloor}{\isasymlfloor}x{\isasymrfloor}{\isasymrfloor}{\isacharparenright}{\kern0pt}\ mb{\isacharparenright}{\kern0pt}{\isachardoublequoteclose}}%
\SNIP{definition:selectBrakeCaliper----------------0}{%
\setisabellecontext{Brake{\isacharunderscore}{\kern0pt}System}%
\isakeywordONE{definition}\isamarkupfalse%
\ select\isactrlsub B\isactrlsub r\isactrlsub a\isactrlsub k\isactrlsub e\isactrlsub C\isactrlsub a\isactrlsub l\isactrlsub i\isactrlsub p\isactrlsub e\isactrlsub r{\isasymF}{\isasymI}{\isasymT}{\isasymT}{\isasymI}{\isasymN}{\isasymG}{\isasymP}{\isasymO}{\isasymS}{\isasymI}{\isasymT}{\isasymI}{\isasymO}{\isasymN}\ {\isacharcolon}{\kern0pt}{\isacharcolon}{\kern0pt}\ {\isachardoublequoteopen}{\isacharparenleft}{\kern0pt}{\isacharparenleft}{\kern0pt}{\isacharprime}{\kern0pt}{\isasymalpha}\ {\isasymRightarrow}\ {\isacharprime}{\kern0pt}{\isasymbeta}\ {\isasymRightarrow}\isanewline}%
\SNIP{definition:selectBrakeCaliper----------------1}{%
\ \ \ \ \ \ \ \ \ \ \ \ \ \ \ \ \ \ \ \ \ \ \ \ \ \ \ \ \ \ \ \ \ \ \ \ \ \ \ \ \ \ \ \ \ \ \ \ \ \ \ \ \ \ \ \ {\isasymlangle}{\isasymlangle}{\isacharprime}{\kern0pt}{\isasymalpha}{\isasymrangle}\isactrlsub {\isasymbottom}{\isasymrangle}\isactrlsub {\isasymbottom}{\isacharparenright}{\kern0pt}\ {\isasymRightarrow}\isanewline}%
\SNIP{definition:selectBrakeCaliper----------------2}{%
\ \ \ \ \ \ \ \ \ \ \ \ \ \ \ \ \ \ \ \ \ \ \ \ \ \ \ \ \ \ \ \ \ \ \ \ \ \ \ \ \ \ \ \ \ \ \ \ \ \ \ \ \ \ string\ {\isasymRightarrow}\ {\isacharprime}{\kern0pt}a{\isacharcolon}{\kern0pt}{\isacharcolon}{\kern0pt}null{\isacharparenright}{\kern0pt}\ {\isasymRightarrow}\isanewline}%
\SNIP{definition:selectBrakeCaliper----------------3}{%
\ \ \ \ \ \ \ \ \ \ \ \ \ \ \ \ \ \ \ \ \ \ \ \ \ \ \ \ \ \ \ \ \ \ \ \ \ \ \ \ \ \ \ \ \ \ \ \ \ \ \ \ {\isasymT}\isactrlsub B\isactrlsub r\isactrlsub a\isactrlsub k\isactrlsub e\isactrlsub C\isactrlsub a\isactrlsub l\isactrlsub i\isactrlsub p\isactrlsub e\isactrlsub r\ {\isasymRightarrow}\ {\isacharprime}{\kern0pt}a{\isachardoublequoteclose}\ \isakeywordTWO{where}\isanewline}%
\SNIP{definition:selectBrakeCaliper----------------4}{%
\ \ {\isachardoublequoteopen}select\isactrlsub B\isactrlsub r\isactrlsub a\isactrlsub k\isactrlsub e\isactrlsub C\isactrlsub a\isactrlsub l\isactrlsub i\isactrlsub p\isactrlsub e\isactrlsub r{\isasymF}{\isasymI}{\isasymT}{\isasymT}{\isasymI}{\isasymN}{\isasymG}{\isasymP}{\isasymO}{\isasymS}{\isasymI}{\isasymT}{\isasymI}{\isasymO}{\isasymN}\ f\ {\isasymequiv}\ {\isacharparenleft}{\kern0pt}{\isasymlambda}\ X{\isacharcolon}{\kern0pt}{\isacharcolon}{\kern0pt}{\isasymT}\isactrlsub B\isactrlsub r\isactrlsub a\isactrlsub k\isactrlsub e\isactrlsub C\isactrlsub a\isactrlsub l\isactrlsub i\isactrlsub p\isactrlsub e\isactrlsub r{\isachardot}{\kern0pt}\isanewline}%
\SNIP{definition:selectBrakeCaliper----------------5}{%
\ \ \ \ \ \ case\ X\ of\isanewline}%
\SNIP{definition:selectBrakeCaliper----------------6}{%
\ \ \ \ \ \ \ \ {\isacharparenleft}{\kern0pt}mk\isactrlsub B\isactrlsub r\isactrlsub a\isactrlsub k\isactrlsub e\isactrlsub C\isactrlsub a\isactrlsub l\isactrlsub i\isactrlsub p\isactrlsub e\isactrlsub r\ {\isacharparenleft}{\kern0pt}{\isacharunderscore}{\kern0pt}{\isacharcolon}{\kern0pt}{\isacharcolon}{\kern0pt}oid{\isacharparenright}{\kern0pt}\ {\isacharunderscore}{\kern0pt}\ {\isacharunderscore}{\kern0pt}\ {\isasymbottom}\ {\isacharunderscore}{\kern0pt}\ {\isacharunderscore}{\kern0pt}\ {\isacharunderscore}{\kern0pt}{\isacharparenright}{\kern0pt}\ \ \ {\isasymRightarrow}\ null\ {\isacharbar}{\kern0pt}\isanewline}%
\SNIP{definition:selectBrakeCaliper----------------7}{%
\ \ \ \ \ \ \ \ {\isacharparenleft}{\kern0pt}mk\isactrlsub B\isactrlsub r\isactrlsub a\isactrlsub k\isactrlsub e\isactrlsub C\isactrlsub a\isactrlsub l\isactrlsub i\isactrlsub p\isactrlsub e\isactrlsub r\ {\isacharparenleft}{\kern0pt}{\isacharunderscore}{\kern0pt}{\isacharcolon}{\kern0pt}{\isacharcolon}{\kern0pt}oid{\isacharparenright}{\kern0pt}\ {\isacharunderscore}{\kern0pt}\ {\isacharunderscore}{\kern0pt}\ {\isasymlfloor}mb{\isacharcolon}{\kern0pt}{\isacharcolon}{\kern0pt}string{\isasymrfloor}\ {\isacharunderscore}{\kern0pt}\ {\isacharunderscore}{\kern0pt}\ {\isacharunderscore}{\kern0pt}{\isacharparenright}{\kern0pt}\ {\isasymRightarrow}\isanewline}%
\SNIP{definition:selectBrakeCaliper----------------8}{%
\ \ \ \ \ \ \ \ \ \ f\ {\isacharparenleft}{\kern0pt}{\isasymlambda}\ {\isacharparenleft}{\kern0pt}x{\isacharcolon}{\kern0pt}{\isacharcolon}{\kern0pt}{\isacharprime}{\kern0pt}{\isasymalpha}{\isacharparenright}{\kern0pt}\ {\isacharparenleft}{\kern0pt}{\isacharunderscore}{\kern0pt}{\isacharcolon}{\kern0pt}{\isacharcolon}{\kern0pt}{\isacharprime}{\kern0pt}{\isasymbeta}{\isacharparenright}{\kern0pt}{\isachardot}{\kern0pt}\ {\isasymlfloor}{\isasymlfloor}x{\isasymrfloor}{\isasymrfloor}{\isacharparenright}{\kern0pt}\ mb{\isacharparenright}{\kern0pt}{\isachardoublequoteclose}}%
\SNIP{definition:selectBrakeCaliper---0}{%
\setisabellecontext{Brake{\isacharunderscore}{\kern0pt}System}%
\isakeywordONE{definition}\isamarkupfalse%
\ select\isactrlsub B\isactrlsub r\isactrlsub a\isactrlsub k\isactrlsub e\isactrlsub C\isactrlsub a\isactrlsub l\isactrlsub i\isactrlsub p\isactrlsub e\isactrlsub r{\isasymI}{\isasymD}\ {\isacharcolon}{\kern0pt}{\isacharcolon}{\kern0pt}\ {\isachardoublequoteopen}{\isacharparenleft}{\kern0pt}{\isacharparenleft}{\kern0pt}{\isacharprime}{\kern0pt}{\isasymalpha}\ {\isasymRightarrow}\ {\isacharprime}{\kern0pt}{\isasymbeta}\ {\isasymRightarrow}\ {\isasymlangle}{\isasymlangle}{\isacharprime}{\kern0pt}{\isasymalpha}{\isasymrangle}\isactrlsub {\isasymbottom}{\isasymrangle}\isactrlsub {\isasymbottom}{\isacharparenright}{\kern0pt}\ {\isasymRightarrow}\ string\ {\isasymRightarrow}\ {\isacharprime}{\kern0pt}a{\isacharcolon}{\kern0pt}{\isacharcolon}{\kern0pt}null{\isacharparenright}{\kern0pt}\ {\isasymRightarrow}\isanewline}%
\SNIP{definition:selectBrakeCaliper---1}{%
\ \ \ \ \ \ \ \ \ \ \ \ \ \ \ \ \ \ \ \ \ \ \ \ \ \ \ \ \ \ \ \ \ \ \ \ {\isasymT}\isactrlsub B\isactrlsub r\isactrlsub a\isactrlsub k\isactrlsub e\isactrlsub C\isactrlsub a\isactrlsub l\isactrlsub i\isactrlsub p\isactrlsub e\isactrlsub r\ {\isasymRightarrow}\ {\isacharprime}{\kern0pt}a{\isachardoublequoteclose}\ \isakeywordTWO{where}\isanewline}%
\SNIP{definition:selectBrakeCaliper---2}{%
\ \ {\isachardoublequoteopen}select\isactrlsub B\isactrlsub r\isactrlsub a\isactrlsub k\isactrlsub e\isactrlsub C\isactrlsub a\isactrlsub l\isactrlsub i\isactrlsub p\isactrlsub e\isactrlsub r{\isasymI}{\isasymD}\ f\ {\isasymequiv}\ {\isacharparenleft}{\kern0pt}{\isasymlambda}\ X{\isacharcolon}{\kern0pt}{\isacharcolon}{\kern0pt}{\isasymT}\isactrlsub B\isactrlsub r\isactrlsub a\isactrlsub k\isactrlsub e\isactrlsub C\isactrlsub a\isactrlsub l\isactrlsub i\isactrlsub p\isactrlsub e\isactrlsub r{\isachardot}{\kern0pt}\isanewline}%
\SNIP{definition:selectBrakeCaliper---3}{%
\ \ \ \ \ \ case\ X\ of\isanewline}%
\SNIP{definition:selectBrakeCaliper---4}{%
\ \ \ \ \ \ \ \ {\isacharparenleft}{\kern0pt}mk\isactrlsub B\isactrlsub r\isactrlsub a\isactrlsub k\isactrlsub e\isactrlsub C\isactrlsub a\isactrlsub l\isactrlsub i\isactrlsub p\isactrlsub e\isactrlsub r\ {\isacharparenleft}{\kern0pt}{\isacharunderscore}{\kern0pt}{\isacharcolon}{\kern0pt}{\isacharcolon}{\kern0pt}oid{\isacharparenright}{\kern0pt}\ {\isacharunderscore}{\kern0pt}\ {\isacharunderscore}{\kern0pt}\ {\isacharunderscore}{\kern0pt}\ {\isasymbottom}\ {\isacharunderscore}{\kern0pt}\ {\isacharunderscore}{\kern0pt}{\isacharparenright}{\kern0pt}\ \ \ {\isasymRightarrow}\ null\ {\isacharbar}{\kern0pt}\isanewline}%
\SNIP{definition:selectBrakeCaliper---5}{%
\ \ \ \ \ \ \ \ {\isacharparenleft}{\kern0pt}mk\isactrlsub B\isactrlsub r\isactrlsub a\isactrlsub k\isactrlsub e\isactrlsub C\isactrlsub a\isactrlsub l\isactrlsub i\isactrlsub p\isactrlsub e\isactrlsub r\ {\isacharparenleft}{\kern0pt}{\isacharunderscore}{\kern0pt}{\isacharcolon}{\kern0pt}{\isacharcolon}{\kern0pt}oid{\isacharparenright}{\kern0pt}\ {\isacharunderscore}{\kern0pt}\ {\isacharunderscore}{\kern0pt}\ {\isacharunderscore}{\kern0pt}\ {\isasymlfloor}mb{\isacharcolon}{\kern0pt}{\isacharcolon}{\kern0pt}string{\isasymrfloor}\ {\isacharunderscore}{\kern0pt}\ {\isacharunderscore}{\kern0pt}{\isacharparenright}{\kern0pt}\ {\isasymRightarrow}\isanewline}%
\SNIP{definition:selectBrakeCaliper---6}{%
\ \ \ \ \ \ \ \ \ \ f\ {\isacharparenleft}{\kern0pt}{\isasymlambda}\ {\isacharparenleft}{\kern0pt}x{\isacharcolon}{\kern0pt}{\isacharcolon}{\kern0pt}{\isacharprime}{\kern0pt}{\isasymalpha}{\isacharparenright}{\kern0pt}\ {\isacharparenleft}{\kern0pt}{\isacharunderscore}{\kern0pt}{\isacharcolon}{\kern0pt}{\isacharcolon}{\kern0pt}{\isacharprime}{\kern0pt}{\isasymbeta}{\isacharparenright}{\kern0pt}{\isachardot}{\kern0pt}\ {\isasymlfloor}{\isasymlfloor}x{\isasymrfloor}{\isasymrfloor}{\isacharparenright}{\kern0pt}\ mb{\isacharparenright}{\kern0pt}{\isachardoublequoteclose}}%
\SNIP{text:dda699-0}{%
\setisabellecontext{Brake{\isacharunderscore}{\kern0pt}System}%
BrakeCaliper's containment association {\isasymB}{\isasymR}{\isasymA}{\isasymK}{\isasymE}{\isasymP}{\isasymA}{\isasymD}{\isasymS} to BrakePad\isamarkuptrue%
}%
\SNIP{definition:selectBrakeCaliper----------0}{%
\setisabellecontext{Brake{\isacharunderscore}{\kern0pt}System}%
\isakeywordONE{definition}\isamarkupfalse%
\ select\isactrlsub B\isactrlsub r\isactrlsub a\isactrlsub k\isactrlsub e\isactrlsub C\isactrlsub a\isactrlsub l\isactrlsub i\isactrlsub p\isactrlsub e\isactrlsub r{\isasymB}{\isasymR}{\isasymA}{\isasymK}{\isasymE}{\isasymP}{\isasymA}{\isasymD}{\isasymS}\ {\isacharcolon}{\kern0pt}{\isacharcolon}{\kern0pt}\ {\isachardoublequoteopen}{\isacharparenleft}{\kern0pt}{\isacharparenleft}{\kern0pt}{\isacharprime}{\kern0pt}{\isasymalpha}\ {\isasymRightarrow}\ {\isacharprime}{\kern0pt}{\isasymbeta}\ {\isasymRightarrow}\ {\isasymlangle}{\isasymlangle}{\isacharprime}{\kern0pt}{\isasymalpha}{\isasymrangle}\isactrlsub {\isasymbottom}{\isasymrangle}\isactrlsub {\isasymbottom}{\isacharparenright}{\kern0pt}\ {\isasymRightarrow}\isanewline}%
\SNIP{definition:selectBrakeCaliper----------1}{%
\ \ \ \ \ \ \ \ \ \ \ \ \ \ \ \ \ \ \ \ \ \ \ \ \ \ \ \ \ \ \ \ \ \ \ \ \ \ \ \ \ \ \ \ \ \ \ \ {\isacharprime}{\kern0pt}b\ {\isasymRightarrow}\ {\isacharparenleft}{\kern0pt}{\isacharprime}{\kern0pt}{\isasymAA}{\isacharcomma}{\kern0pt}{\isacharprime}{\kern0pt}a{\isacharcolon}{\kern0pt}{\isacharcolon}{\kern0pt}null{\isacharparenright}{\kern0pt}\ val{\isacharparenright}{\kern0pt}\ {\isasymRightarrow}\isanewline}%
\SNIP{definition:selectBrakeCaliper----------2}{%
\ \ \ \ \ \ \ \ \ \ \ \ \ \ \ \ \ \ \ \ \ \ \ \ \ \ \ \ \ \ \ \ \ \ \ \ \ \ \ \ \ \ \ \ \ \ {\isacharprime}{\kern0pt}b\ list\ {\isasymRightarrow}\ {\isacharparenleft}{\kern0pt}{\isacharprime}{\kern0pt}{\isasymAA}{\isacharcomma}{\kern0pt}{\isacharprime}{\kern0pt}a{\isacharparenright}{\kern0pt}\ Set{\isachardoublequoteclose}\ \isakeywordTWO{where}\isanewline}%
\SNIP{definition:selectBrakeCaliper----------3}{%
\ \ {\isachardoublequoteopen}select\isactrlsub B\isactrlsub r\isactrlsub a\isactrlsub k\isactrlsub e\isactrlsub C\isactrlsub a\isactrlsub l\isactrlsub i\isactrlsub p\isactrlsub e\isactrlsub r{\isasymB}{\isasymR}{\isasymA}{\isasymK}{\isasymE}{\isasymP}{\isasymA}{\isasymD}{\isasymS}\ f\ {\isasymequiv}\ select{\isacharunderscore}{\kern0pt}object\isactrlsub S\isactrlsub e\isactrlsub t\ {\isacharparenleft}{\kern0pt}f\ {\isacharparenleft}{\kern0pt}{\isasymlambda}\ {\isacharparenleft}{\kern0pt}x{\isacharcolon}{\kern0pt}{\isacharcolon}{\kern0pt}{\isacharprime}{\kern0pt}{\isasymalpha}{\isacharparenright}{\kern0pt}\ {\isacharparenleft}{\kern0pt}{\isacharunderscore}{\kern0pt}{\isacharcolon}{\kern0pt}{\isacharcolon}{\kern0pt}{\isacharprime}{\kern0pt}{\isasymbeta}{\isacharparenright}{\kern0pt}{\isachardot}{\kern0pt}\ {\isasymlfloor}{\isasymlfloor}x{\isasymrfloor}{\isasymrfloor}{\isacharparenright}{\kern0pt}{\isacharparenright}{\kern0pt}{\isachardoublequoteclose}}%
\SNIP{definition:selectBrakeCaliper-------------------0}{%
\setisabellecontext{Brake{\isacharunderscore}{\kern0pt}System}%
\isakeywordONE{definition}\isamarkupfalse%
\ select\isactrlsub B\isactrlsub r\isactrlsub a\isactrlsub k\isactrlsub e\isactrlsub C\isactrlsub a\isactrlsub l\isactrlsub i\isactrlsub p\isactrlsub e\isactrlsub r{\isasymP}{\isasymI}{\isasymS}{\isasymT}{\isasymO}{\isasymN}{\isasymD}{\isasymI}{\isasymA}{\isasymM}{\isasymE}{\isasymT}{\isasymE}{\isasymR}{\isasymI}{\isasymN}{\isasymM}{\isasymM}\ {\isacharcolon}{\kern0pt}{\isacharcolon}{\kern0pt}\ {\isachardoublequoteopen}{\isacharparenleft}{\kern0pt}{\isacharparenleft}{\kern0pt}{\isacharprime}{\kern0pt}{\isasymalpha}\ {\isasymRightarrow}\ {\isacharprime}{\kern0pt}{\isasymbeta}\ {\isasymRightarrow}\isanewline}%
\SNIP{definition:selectBrakeCaliper-------------------1}{%
\ \ \ \ \ \ \ \ \ \ \ \ \ \ \ \ \ \ \ \ \ \ \ \ \ \ \ \ \ \ \ \ \ \ \ \ \ \ \ \ \ \ \ \ \ \ \ \ \ \ \ \ \ \ \ \ \ \ \ \ \ \ \ \ {\isasymlangle}{\isasymlangle}{\isacharprime}{\kern0pt}{\isasymalpha}{\isasymrangle}\isactrlsub {\isasymbottom}{\isasymrangle}\isactrlsub {\isasymbottom}{\isacharparenright}{\kern0pt}\ {\isasymRightarrow}\isanewline}%
\SNIP{definition:selectBrakeCaliper-------------------2}{%
\ \ \ \ \ \ \ \ \ \ \ \ \ \ \ \ \ \ \ \ \ \ \ \ \ \ \ \ \ \ \ \ \ \ \ \ \ \ \ \ \ \ \ \ \ \ \ \ \ \ \ \ \ \ \ \ \ \ \ \ \ \ int\ {\isasymRightarrow}\ {\isacharprime}{\kern0pt}a{\isacharcolon}{\kern0pt}{\isacharcolon}{\kern0pt}null{\isacharparenright}{\kern0pt}\ {\isasymRightarrow}\isanewline}%
\SNIP{definition:selectBrakeCaliper-------------------3}{%
\ \ \ \ \ \ \ \ \ \ \ \ \ \ \ \ \ \ \ \ \ \ \ \ \ \ \ \ \ \ \ \ \ \ \ \ \ \ \ \ \ \ \ \ \ \ \ \ \ \ \ \ \ \ \ \ \ \ \ \ {\isasymT}\isactrlsub B\isactrlsub r\isactrlsub a\isactrlsub k\isactrlsub e\isactrlsub C\isactrlsub a\isactrlsub l\isactrlsub i\isactrlsub p\isactrlsub e\isactrlsub r\ {\isasymRightarrow}\ {\isacharprime}{\kern0pt}a{\isachardoublequoteclose}\ \isakeywordTWO{where}\isanewline}%
\SNIP{definition:selectBrakeCaliper-------------------4}{%
\ \ {\isachardoublequoteopen}select\isactrlsub B\isactrlsub r\isactrlsub a\isactrlsub k\isactrlsub e\isactrlsub C\isactrlsub a\isactrlsub l\isactrlsub i\isactrlsub p\isactrlsub e\isactrlsub r{\isasymP}{\isasymI}{\isasymS}{\isasymT}{\isasymO}{\isasymN}{\isasymD}{\isasymI}{\isasymA}{\isasymM}{\isasymE}{\isasymT}{\isasymE}{\isasymR}{\isasymI}{\isasymN}{\isasymM}{\isasymM}\ f\ {\isasymequiv}\ {\isacharparenleft}{\kern0pt}{\isasymlambda}\ X{\isacharcolon}{\kern0pt}{\isacharcolon}{\kern0pt}{\isasymT}\isactrlsub B\isactrlsub r\isactrlsub a\isactrlsub k\isactrlsub e\isactrlsub C\isactrlsub a\isactrlsub l\isactrlsub i\isactrlsub p\isactrlsub e\isactrlsub r{\isachardot}{\kern0pt}\isanewline}%
\SNIP{definition:selectBrakeCaliper-------------------5}{%
\ \ \ \ \ \ case\ X\ of\isanewline}%
\SNIP{definition:selectBrakeCaliper-------------------6}{%
\ \ \ \ \ \ \ \ {\isacharparenleft}{\kern0pt}mk\isactrlsub B\isactrlsub r\isactrlsub a\isactrlsub k\isactrlsub e\isactrlsub C\isactrlsub a\isactrlsub l\isactrlsub i\isactrlsub p\isactrlsub e\isactrlsub r\ {\isacharparenleft}{\kern0pt}{\isacharunderscore}{\kern0pt}{\isacharcolon}{\kern0pt}{\isacharcolon}{\kern0pt}oid{\isacharparenright}{\kern0pt}\ {\isacharunderscore}{\kern0pt}\ {\isacharunderscore}{\kern0pt}\ {\isacharunderscore}{\kern0pt}\ {\isacharunderscore}{\kern0pt}\ {\isasymbottom}\ {\isacharunderscore}{\kern0pt}{\isacharparenright}{\kern0pt}\ \ \ {\isasymRightarrow}\ null\ {\isacharbar}{\kern0pt}\isanewline}%
\SNIP{definition:selectBrakeCaliper-------------------7}{%
\ \ \ \ \ \ \ \ {\isacharparenleft}{\kern0pt}mk\isactrlsub B\isactrlsub r\isactrlsub a\isactrlsub k\isactrlsub e\isactrlsub C\isactrlsub a\isactrlsub l\isactrlsub i\isactrlsub p\isactrlsub e\isactrlsub r\ {\isacharparenleft}{\kern0pt}{\isacharunderscore}{\kern0pt}{\isacharcolon}{\kern0pt}{\isacharcolon}{\kern0pt}oid{\isacharparenright}{\kern0pt}\ {\isacharunderscore}{\kern0pt}\ {\isacharunderscore}{\kern0pt}\ {\isacharunderscore}{\kern0pt}\ {\isacharunderscore}{\kern0pt}\ {\isasymlfloor}mb{\isacharcolon}{\kern0pt}{\isacharcolon}{\kern0pt}int{\isasymrfloor}\ {\isacharunderscore}{\kern0pt}{\isacharparenright}{\kern0pt}\ {\isasymRightarrow}\isanewline}%
\SNIP{definition:selectBrakeCaliper-------------------8}{%
\ \ \ \ \ \ \ \ \ \ f\ {\isacharparenleft}{\kern0pt}{\isasymlambda}\ {\isacharparenleft}{\kern0pt}x{\isacharcolon}{\kern0pt}{\isacharcolon}{\kern0pt}{\isacharprime}{\kern0pt}{\isasymalpha}{\isacharparenright}{\kern0pt}\ {\isacharparenleft}{\kern0pt}{\isacharunderscore}{\kern0pt}{\isacharcolon}{\kern0pt}{\isacharcolon}{\kern0pt}{\isacharprime}{\kern0pt}{\isasymbeta}{\isacharparenright}{\kern0pt}{\isachardot}{\kern0pt}\ {\isasymlfloor}{\isasymlfloor}x{\isasymrfloor}{\isasymrfloor}{\isacharparenright}{\kern0pt}\ mb{\isacharparenright}{\kern0pt}{\isachardoublequoteclose}}%
\SNIP{definition:selectBrakeCaliper-----------------------0}{%
\setisabellecontext{Brake{\isacharunderscore}{\kern0pt}System}%
\isakeywordONE{definition}\isamarkupfalse%
\ select\isactrlsub B\isactrlsub r\isactrlsub a\isactrlsub k\isactrlsub e\isactrlsub C\isactrlsub a\isactrlsub l\isactrlsub i\isactrlsub p\isactrlsub e\isactrlsub r{\isasymB}{\isasymR}{\isasymA}{\isasymK}{\isasymE}{\isasymD}{\isasymI}{\isasymS}{\isasymK}{\isasymT}{\isasymH}{\isasymI}{\isasymC}{\isasymK}{\isasymN}{\isasymE}{\isasymS}{\isasymS}{\isasymI}{\isasymN}{\isasymM}{\isasymM}\ {\isacharcolon}{\kern0pt}{\isacharcolon}{\kern0pt}\ {\isachardoublequoteopen}{\isacharparenleft}{\kern0pt}{\isacharparenleft}{\kern0pt}{\isacharprime}{\kern0pt}{\isasymalpha}\ {\isasymRightarrow}\ {\isacharprime}{\kern0pt}{\isasymbeta}\ {\isasymRightarrow}\isanewline}%
\SNIP{definition:selectBrakeCaliper-----------------------1}{%
\ \ \ \ \ \ \ \ \ \ \ \ \ \ \ \ \ \ \ \ \ \ \ \ \ \ \ \ \ \ \ \ \ \ \ \ \ \ \ \ \ \ \ \ \ \ \ \ \ \ \ \ \ \ \ \ \ \ \ \ \ \ \ \ \ \ \ \ {\isasymlangle}{\isasymlangle}{\isacharprime}{\kern0pt}{\isasymalpha}{\isasymrangle}\isactrlsub {\isasymbottom}{\isasymrangle}\isactrlsub {\isasymbottom}{\isacharparenright}{\kern0pt}\ {\isasymRightarrow}\isanewline}%
\SNIP{definition:selectBrakeCaliper-----------------------2}{%
\ \ \ \ \ \ \ \ \ \ \ \ \ \ \ \ \ \ \ \ \ \ \ \ \ \ \ \ \ \ \ \ \ \ \ \ \ \ \ \ \ \ \ \ \ \ \ \ \ \ \ \ \ \ \ \ \ \ \ \ \ \ \ \ \ \ int\ {\isasymRightarrow}\ {\isacharprime}{\kern0pt}a{\isacharcolon}{\kern0pt}{\isacharcolon}{\kern0pt}null{\isacharparenright}{\kern0pt}\ {\isasymRightarrow}\isanewline}%
\SNIP{definition:selectBrakeCaliper-----------------------3}{%
\ \ \ \ \ \ \ \ \ \ \ \ \ \ \ \ \ \ \ \ \ \ \ \ \ \ \ \ \ \ \ \ \ \ \ \ \ \ \ \ \ \ \ \ \ \ \ \ \ \ \ \ \ \ \ \ \ \ \ \ \ \ \ \ {\isasymT}\isactrlsub B\isactrlsub r\isactrlsub a\isactrlsub k\isactrlsub e\isactrlsub C\isactrlsub a\isactrlsub l\isactrlsub i\isactrlsub p\isactrlsub e\isactrlsub r\ {\isasymRightarrow}\ {\isacharprime}{\kern0pt}a{\isachardoublequoteclose}\ \isakeywordTWO{where}\isanewline}%
\SNIP{definition:selectBrakeCaliper-----------------------4}{%
\ \ {\isachardoublequoteopen}select\isactrlsub B\isactrlsub r\isactrlsub a\isactrlsub k\isactrlsub e\isactrlsub C\isactrlsub a\isactrlsub l\isactrlsub i\isactrlsub p\isactrlsub e\isactrlsub r{\isasymB}{\isasymR}{\isasymA}{\isasymK}{\isasymE}{\isasymD}{\isasymI}{\isasymS}{\isasymK}{\isasymT}{\isasymH}{\isasymI}{\isasymC}{\isasymK}{\isasymN}{\isasymE}{\isasymS}{\isasymS}{\isasymI}{\isasymN}{\isasymM}{\isasymM}\ f\ {\isasymequiv}\ {\isacharparenleft}{\kern0pt}{\isasymlambda}\ X{\isacharcolon}{\kern0pt}{\isacharcolon}{\kern0pt}{\isasymT}\isactrlsub B\isactrlsub r\isactrlsub a\isactrlsub k\isactrlsub e\isactrlsub C\isactrlsub a\isactrlsub l\isactrlsub i\isactrlsub p\isactrlsub e\isactrlsub r{\isachardot}{\kern0pt}\isanewline}%
\SNIP{definition:selectBrakeCaliper-----------------------5}{%
\ \ \ \ \ \ case\ X\ of\isanewline}%
\SNIP{definition:selectBrakeCaliper-----------------------6}{%
\ \ \ \ \ \ \ \ {\isacharparenleft}{\kern0pt}mk\isactrlsub B\isactrlsub r\isactrlsub a\isactrlsub k\isactrlsub e\isactrlsub C\isactrlsub a\isactrlsub l\isactrlsub i\isactrlsub p\isactrlsub e\isactrlsub r\ {\isacharparenleft}{\kern0pt}{\isacharunderscore}{\kern0pt}{\isacharcolon}{\kern0pt}{\isacharcolon}{\kern0pt}oid{\isacharparenright}{\kern0pt}\ {\isacharunderscore}{\kern0pt}\ {\isacharunderscore}{\kern0pt}\ {\isacharunderscore}{\kern0pt}\ {\isacharunderscore}{\kern0pt}\ {\isacharunderscore}{\kern0pt}\ {\isasymbottom}{\isacharparenright}{\kern0pt}\ \ \ {\isasymRightarrow}\ null\ {\isacharbar}{\kern0pt}\isanewline}%
\SNIP{definition:selectBrakeCaliper-----------------------7}{%
\ \ \ \ \ \ \ \ {\isacharparenleft}{\kern0pt}mk\isactrlsub B\isactrlsub r\isactrlsub a\isactrlsub k\isactrlsub e\isactrlsub C\isactrlsub a\isactrlsub l\isactrlsub i\isactrlsub p\isactrlsub e\isactrlsub r\ {\isacharparenleft}{\kern0pt}{\isacharunderscore}{\kern0pt}{\isacharcolon}{\kern0pt}{\isacharcolon}{\kern0pt}oid{\isacharparenright}{\kern0pt}\ {\isacharunderscore}{\kern0pt}\ {\isacharunderscore}{\kern0pt}\ {\isacharunderscore}{\kern0pt}\ {\isacharunderscore}{\kern0pt}\ {\isacharunderscore}{\kern0pt}\ {\isasymlfloor}mb{\isacharcolon}{\kern0pt}{\isacharcolon}{\kern0pt}int{\isasymrfloor}{\isacharparenright}{\kern0pt}\ {\isasymRightarrow}\isanewline}%
\SNIP{definition:selectBrakeCaliper-----------------------8}{%
\ \ \ \ \ \ \ \ \ \ f\ {\isacharparenleft}{\kern0pt}{\isasymlambda}\ {\isacharparenleft}{\kern0pt}x{\isacharcolon}{\kern0pt}{\isacharcolon}{\kern0pt}{\isacharprime}{\kern0pt}{\isasymalpha}{\isacharparenright}{\kern0pt}\ {\isacharparenleft}{\kern0pt}{\isacharunderscore}{\kern0pt}{\isacharcolon}{\kern0pt}{\isacharcolon}{\kern0pt}{\isacharprime}{\kern0pt}{\isasymbeta}{\isacharparenright}{\kern0pt}{\isachardot}{\kern0pt}\ {\isasymlfloor}{\isasymlfloor}x{\isasymrfloor}{\isasymrfloor}{\isacharparenright}{\kern0pt}\ mb{\isacharparenright}{\kern0pt}{\isachardoublequoteclose}}%
\SNIP{definition:selectParameter---0}{%
\setisabellecontext{Brake{\isacharunderscore}{\kern0pt}System}%
\isakeywordONE{definition}\isamarkupfalse%
\ select\isactrlsub P\isactrlsub a\isactrlsub r\isactrlsub a\isactrlsub m\isactrlsub e\isactrlsub t\isactrlsub e\isactrlsub r{\isasymI}{\isasymD}\ {\isacharcolon}{\kern0pt}{\isacharcolon}{\kern0pt}\ {\isachardoublequoteopen}{\isacharparenleft}{\kern0pt}{\isacharparenleft}{\kern0pt}{\isacharprime}{\kern0pt}{\isasymalpha}\ {\isasymRightarrow}\ {\isacharprime}{\kern0pt}{\isasymbeta}\ {\isasymRightarrow}\ {\isasymlangle}{\isasymlangle}{\isacharprime}{\kern0pt}{\isasymalpha}{\isasymrangle}\isactrlsub {\isasymbottom}{\isasymrangle}\isactrlsub {\isasymbottom}{\isacharparenright}{\kern0pt}\ {\isasymRightarrow}\ string\ {\isasymRightarrow}\ {\isacharprime}{\kern0pt}a{\isacharcolon}{\kern0pt}{\isacharcolon}{\kern0pt}null{\isacharparenright}{\kern0pt}\ {\isasymRightarrow}\isanewline}%
\SNIP{definition:selectParameter---1}{%
\ \ \ \ \ \ \ \ \ \ \ \ \ \ \ \ \ \ \ \ \ \ \ \ \ \ \ \ \ \ \ \ \ \ {\isasymT}\isactrlsub P\isactrlsub a\isactrlsub r\isactrlsub a\isactrlsub m\isactrlsub e\isactrlsub t\isactrlsub e\isactrlsub r\ {\isasymRightarrow}\ {\isacharprime}{\kern0pt}a{\isachardoublequoteclose}\ \isakeywordTWO{where}\isanewline}%
\SNIP{definition:selectParameter---2}{%
\ \ {\isachardoublequoteopen}select\isactrlsub P\isactrlsub a\isactrlsub r\isactrlsub a\isactrlsub m\isactrlsub e\isactrlsub t\isactrlsub e\isactrlsub r{\isasymI}{\isasymD}\ f\ {\isasymequiv}\ {\isacharparenleft}{\kern0pt}{\isasymlambda}\ X{\isacharcolon}{\kern0pt}{\isacharcolon}{\kern0pt}{\isasymT}\isactrlsub P\isactrlsub a\isactrlsub r\isactrlsub a\isactrlsub m\isactrlsub e\isactrlsub t\isactrlsub e\isactrlsub r{\isachardot}{\kern0pt}\isanewline}%
\SNIP{definition:selectParameter---3}{%
\ \ \ \ \ \ case\ X\ of\isanewline}%
\SNIP{definition:selectParameter---4}{%
\ \ \ \ \ \ \ \ {\isacharparenleft}{\kern0pt}mk\isactrlsub P\isactrlsub a\isactrlsub r\isactrlsub a\isactrlsub m\isactrlsub e\isactrlsub t\isactrlsub e\isactrlsub r\ {\isacharparenleft}{\kern0pt}{\isacharunderscore}{\kern0pt}{\isacharcolon}{\kern0pt}{\isacharcolon}{\kern0pt}oid{\isacharparenright}{\kern0pt}\ {\isasymbottom}\ {\isacharunderscore}{\kern0pt}\ {\isacharunderscore}{\kern0pt}{\isacharparenright}{\kern0pt}\ \ \ {\isasymRightarrow}\ null\ {\isacharbar}{\kern0pt}\isanewline}%
\SNIP{definition:selectParameter---5}{%
\ \ \ \ \ \ \ \ {\isacharparenleft}{\kern0pt}mk\isactrlsub P\isactrlsub a\isactrlsub r\isactrlsub a\isactrlsub m\isactrlsub e\isactrlsub t\isactrlsub e\isactrlsub r\ {\isacharparenleft}{\kern0pt}{\isacharunderscore}{\kern0pt}{\isacharcolon}{\kern0pt}{\isacharcolon}{\kern0pt}oid{\isacharparenright}{\kern0pt}\ {\isasymlfloor}mb{\isacharcolon}{\kern0pt}{\isacharcolon}{\kern0pt}string{\isasymrfloor}\ {\isacharunderscore}{\kern0pt}\ {\isacharunderscore}{\kern0pt}{\isacharparenright}{\kern0pt}\ {\isasymRightarrow}\isanewline}%
\SNIP{definition:selectParameter---6}{%
\ \ \ \ \ \ \ \ \ \ f\ {\isacharparenleft}{\kern0pt}{\isasymlambda}\ {\isacharparenleft}{\kern0pt}x{\isacharcolon}{\kern0pt}{\isacharcolon}{\kern0pt}{\isacharprime}{\kern0pt}{\isasymalpha}{\isacharparenright}{\kern0pt}\ {\isacharparenleft}{\kern0pt}{\isacharunderscore}{\kern0pt}{\isacharcolon}{\kern0pt}{\isacharcolon}{\kern0pt}{\isacharprime}{\kern0pt}{\isasymbeta}{\isacharparenright}{\kern0pt}{\isachardot}{\kern0pt}\ {\isasymlfloor}{\isasymlfloor}x{\isasymrfloor}{\isasymrfloor}{\isacharparenright}{\kern0pt}\ mb{\isacharparenright}{\kern0pt}{\isachardoublequoteclose}}%
\SNIP{definition:selectParameter-----0}{%
\setisabellecontext{Brake{\isacharunderscore}{\kern0pt}System}%
\isakeywordONE{definition}\isamarkupfalse%
\ select\isactrlsub P\isactrlsub a\isactrlsub r\isactrlsub a\isactrlsub m\isactrlsub e\isactrlsub t\isactrlsub e\isactrlsub r{\isasymN}{\isasymA}{\isasymM}{\isasymE}\ {\isacharcolon}{\kern0pt}{\isacharcolon}{\kern0pt}\ {\isachardoublequoteopen}{\isacharparenleft}{\kern0pt}{\isacharparenleft}{\kern0pt}{\isacharprime}{\kern0pt}{\isasymalpha}\ {\isasymRightarrow}\ {\isacharprime}{\kern0pt}{\isasymbeta}\ {\isasymRightarrow}\ {\isasymlangle}{\isasymlangle}{\isacharprime}{\kern0pt}{\isasymalpha}{\isasymrangle}\isactrlsub {\isasymbottom}{\isasymrangle}\isactrlsub {\isasymbottom}{\isacharparenright}{\kern0pt}\ {\isasymRightarrow}\isanewline}%
\SNIP{definition:selectParameter-----1}{%
\ \ \ \ \ \ \ \ \ \ \ \ \ \ \ \ \ \ \ \ \ \ \ \ \ \ \ \ \ \ \ \ \ \ \ \ \ \ \ \ string\ {\isasymRightarrow}\ {\isacharprime}{\kern0pt}a{\isacharcolon}{\kern0pt}{\isacharcolon}{\kern0pt}null{\isacharparenright}{\kern0pt}\ {\isasymRightarrow}\isanewline}%
\SNIP{definition:selectParameter-----2}{%
\ \ \ \ \ \ \ \ \ \ \ \ \ \ \ \ \ \ \ \ \ \ \ \ \ \ \ \ \ \ \ \ \ \ \ \ \ \ {\isasymT}\isactrlsub P\isactrlsub a\isactrlsub r\isactrlsub a\isactrlsub m\isactrlsub e\isactrlsub t\isactrlsub e\isactrlsub r\ {\isasymRightarrow}\ {\isacharprime}{\kern0pt}a{\isachardoublequoteclose}\ \isakeywordTWO{where}\isanewline}%
\SNIP{definition:selectParameter-----3}{%
\ \ {\isachardoublequoteopen}select\isactrlsub P\isactrlsub a\isactrlsub r\isactrlsub a\isactrlsub m\isactrlsub e\isactrlsub t\isactrlsub e\isactrlsub r{\isasymN}{\isasymA}{\isasymM}{\isasymE}\ f\ {\isasymequiv}\ {\isacharparenleft}{\kern0pt}{\isasymlambda}\ X{\isacharcolon}{\kern0pt}{\isacharcolon}{\kern0pt}{\isasymT}\isactrlsub P\isactrlsub a\isactrlsub r\isactrlsub a\isactrlsub m\isactrlsub e\isactrlsub t\isactrlsub e\isactrlsub r{\isachardot}{\kern0pt}\isanewline}%
\SNIP{definition:selectParameter-----4}{%
\ \ \ \ \ \ case\ X\ of\isanewline}%
\SNIP{definition:selectParameter-----5}{%
\ \ \ \ \ \ \ \ {\isacharparenleft}{\kern0pt}mk\isactrlsub P\isactrlsub a\isactrlsub r\isactrlsub a\isactrlsub m\isactrlsub e\isactrlsub t\isactrlsub e\isactrlsub r\ {\isacharparenleft}{\kern0pt}{\isacharunderscore}{\kern0pt}{\isacharcolon}{\kern0pt}{\isacharcolon}{\kern0pt}oid{\isacharparenright}{\kern0pt}\ {\isacharunderscore}{\kern0pt}\ {\isasymbottom}\ {\isacharunderscore}{\kern0pt}{\isacharparenright}{\kern0pt}\ \ \ {\isasymRightarrow}\ null\ {\isacharbar}{\kern0pt}\isanewline}%
\SNIP{definition:selectParameter-----6}{%
\ \ \ \ \ \ \ \ {\isacharparenleft}{\kern0pt}mk\isactrlsub P\isactrlsub a\isactrlsub r\isactrlsub a\isactrlsub m\isactrlsub e\isactrlsub t\isactrlsub e\isactrlsub r\ {\isacharparenleft}{\kern0pt}{\isacharunderscore}{\kern0pt}{\isacharcolon}{\kern0pt}{\isacharcolon}{\kern0pt}oid{\isacharparenright}{\kern0pt}\ {\isacharunderscore}{\kern0pt}\ {\isasymlfloor}mb{\isacharcolon}{\kern0pt}{\isacharcolon}{\kern0pt}string{\isasymrfloor}\ {\isacharunderscore}{\kern0pt}{\isacharparenright}{\kern0pt}\ {\isasymRightarrow}\isanewline}%
\SNIP{definition:selectParameter-----7}{%
\ \ \ \ \ \ \ \ \ \ f\ {\isacharparenleft}{\kern0pt}{\isasymlambda}\ {\isacharparenleft}{\kern0pt}x{\isacharcolon}{\kern0pt}{\isacharcolon}{\kern0pt}{\isacharprime}{\kern0pt}{\isasymalpha}{\isacharparenright}{\kern0pt}\ {\isacharparenleft}{\kern0pt}{\isacharunderscore}{\kern0pt}{\isacharcolon}{\kern0pt}{\isacharcolon}{\kern0pt}{\isacharprime}{\kern0pt}{\isasymbeta}{\isacharparenright}{\kern0pt}{\isachardot}{\kern0pt}\ {\isasymlfloor}{\isasymlfloor}x{\isasymrfloor}{\isasymrfloor}{\isacharparenright}{\kern0pt}\ mb{\isacharparenright}{\kern0pt}{\isachardoublequoteclose}}%
\SNIP{definition:selectParameter------------0}{%
\setisabellecontext{Brake{\isacharunderscore}{\kern0pt}System}%
\isakeywordONE{definition}\isamarkupfalse%
\ select\isactrlsub P\isactrlsub a\isactrlsub r\isactrlsub a\isactrlsub m\isactrlsub e\isactrlsub t\isactrlsub e\isactrlsub r{\isasymD}{\isasymE}{\isasymS}{\isasymC}{\isasymR}{\isasymI}{\isasymP}{\isasymT}{\isasymI}{\isasymO}{\isasymN}\ {\isacharcolon}{\kern0pt}{\isacharcolon}{\kern0pt}\ {\isachardoublequoteopen}{\isacharparenleft}{\kern0pt}{\isacharparenleft}{\kern0pt}{\isacharprime}{\kern0pt}{\isasymalpha}\ {\isasymRightarrow}\ {\isacharprime}{\kern0pt}{\isasymbeta}\ {\isasymRightarrow}\ {\isasymlangle}{\isasymlangle}{\isacharprime}{\kern0pt}{\isasymalpha}{\isasymrangle}\isactrlsub {\isasymbottom}{\isasymrangle}\isactrlsub {\isasymbottom}{\isacharparenright}{\kern0pt}\ {\isasymRightarrow}\isanewline}%
\SNIP{definition:selectParameter------------1}{%
\ \ \ \ \ \ \ \ \ \ \ \ \ \ \ \ \ \ \ \ \ \ \ \ \ \ \ \ \ \ \ \ \ \ \ \ \ \ \ \ \ \ \ \ \ \ \ \ string\ {\isasymRightarrow}\ {\isacharprime}{\kern0pt}a{\isacharcolon}{\kern0pt}{\isacharcolon}{\kern0pt}null{\isacharparenright}{\kern0pt}\ {\isasymRightarrow}\isanewline}%
\SNIP{definition:selectParameter------------2}{%
\ \ \ \ \ \ \ \ \ \ \ \ \ \ \ \ \ \ \ \ \ \ \ \ \ \ \ \ \ \ \ \ \ \ \ \ \ \ \ \ \ \ \ \ \ \ {\isasymT}\isactrlsub P\isactrlsub a\isactrlsub r\isactrlsub a\isactrlsub m\isactrlsub e\isactrlsub t\isactrlsub e\isactrlsub r\ {\isasymRightarrow}\ {\isacharprime}{\kern0pt}a{\isachardoublequoteclose}\ \isakeywordTWO{where}\isanewline}%
\SNIP{definition:selectParameter------------3}{%
\ \ {\isachardoublequoteopen}select\isactrlsub P\isactrlsub a\isactrlsub r\isactrlsub a\isactrlsub m\isactrlsub e\isactrlsub t\isactrlsub e\isactrlsub r{\isasymD}{\isasymE}{\isasymS}{\isasymC}{\isasymR}{\isasymI}{\isasymP}{\isasymT}{\isasymI}{\isasymO}{\isasymN}\ f\ {\isasymequiv}\ {\isacharparenleft}{\kern0pt}{\isasymlambda}\ X{\isacharcolon}{\kern0pt}{\isacharcolon}{\kern0pt}{\isasymT}\isactrlsub P\isactrlsub a\isactrlsub r\isactrlsub a\isactrlsub m\isactrlsub e\isactrlsub t\isactrlsub e\isactrlsub r{\isachardot}{\kern0pt}\isanewline}%
\SNIP{definition:selectParameter------------4}{%
\ \ \ \ \ \ case\ X\ of\isanewline}%
\SNIP{definition:selectParameter------------5}{%
\ \ \ \ \ \ \ \ {\isacharparenleft}{\kern0pt}mk\isactrlsub P\isactrlsub a\isactrlsub r\isactrlsub a\isactrlsub m\isactrlsub e\isactrlsub t\isactrlsub e\isactrlsub r\ {\isacharparenleft}{\kern0pt}{\isacharunderscore}{\kern0pt}{\isacharcolon}{\kern0pt}{\isacharcolon}{\kern0pt}oid{\isacharparenright}{\kern0pt}\ {\isacharunderscore}{\kern0pt}\ {\isacharunderscore}{\kern0pt}\ {\isasymbottom}{\isacharparenright}{\kern0pt}\ \ \ {\isasymRightarrow}\ null\ {\isacharbar}{\kern0pt}\isanewline}%
\SNIP{definition:selectParameter------------6}{%
\ \ \ \ \ \ \ \ {\isacharparenleft}{\kern0pt}mk\isactrlsub P\isactrlsub a\isactrlsub r\isactrlsub a\isactrlsub m\isactrlsub e\isactrlsub t\isactrlsub e\isactrlsub r\ {\isacharparenleft}{\kern0pt}{\isacharunderscore}{\kern0pt}{\isacharcolon}{\kern0pt}{\isacharcolon}{\kern0pt}oid{\isacharparenright}{\kern0pt}\ {\isacharunderscore}{\kern0pt}\ {\isacharunderscore}{\kern0pt}\ {\isasymlfloor}mb{\isacharcolon}{\kern0pt}{\isacharcolon}{\kern0pt}string{\isasymrfloor}{\isacharparenright}{\kern0pt}\ {\isasymRightarrow}\isanewline}%
\SNIP{definition:selectParameter------------7}{%
\ \ \ \ \ \ \ \ \ \ f\ {\isacharparenleft}{\kern0pt}{\isasymlambda}\ {\isacharparenleft}{\kern0pt}x{\isacharcolon}{\kern0pt}{\isacharcolon}{\kern0pt}{\isacharprime}{\kern0pt}{\isasymalpha}{\isacharparenright}{\kern0pt}\ {\isacharparenleft}{\kern0pt}{\isacharunderscore}{\kern0pt}{\isacharcolon}{\kern0pt}{\isacharcolon}{\kern0pt}{\isacharprime}{\kern0pt}{\isasymbeta}{\isacharparenright}{\kern0pt}{\isachardot}{\kern0pt}\ {\isasymlfloor}{\isasymlfloor}x{\isasymrfloor}{\isasymrfloor}{\isacharparenright}{\kern0pt}\ mb{\isacharparenright}{\kern0pt}{\isachardoublequoteclose}}%
\SNIP{definition:selectNamespace---0}{%
\setisabellecontext{Brake{\isacharunderscore}{\kern0pt}System}%
\isakeywordONE{definition}\isamarkupfalse%
\ select\isactrlsub N\isactrlsub a\isactrlsub m\isactrlsub e\isactrlsub s\isactrlsub p\isactrlsub a\isactrlsub c\isactrlsub e{\isasymI}{\isasymD}\ {\isacharcolon}{\kern0pt}{\isacharcolon}{\kern0pt}\ {\isachardoublequoteopen}{\isacharparenleft}{\kern0pt}{\isacharparenleft}{\kern0pt}{\isacharprime}{\kern0pt}{\isasymalpha}\ {\isasymRightarrow}\ {\isacharprime}{\kern0pt}{\isasymbeta}\ {\isasymRightarrow}\ {\isasymlangle}{\isasymlangle}{\isacharprime}{\kern0pt}{\isasymalpha}{\isasymrangle}\isactrlsub {\isasymbottom}{\isasymrangle}\isactrlsub {\isasymbottom}{\isacharparenright}{\kern0pt}\ {\isasymRightarrow}\ string\ {\isasymRightarrow}\ {\isacharprime}{\kern0pt}a{\isacharcolon}{\kern0pt}{\isacharcolon}{\kern0pt}null{\isacharparenright}{\kern0pt}\ {\isasymRightarrow}\isanewline}%
\SNIP{definition:selectNamespace---1}{%
\ \ \ \ \ \ \ \ \ \ \ \ \ \ \ \ \ \ \ \ \ \ \ \ \ \ \ \ \ \ \ \ \ \ {\isasymT}\isactrlsub N\isactrlsub a\isactrlsub m\isactrlsub e\isactrlsub s\isactrlsub p\isactrlsub a\isactrlsub c\isactrlsub e\ {\isasymRightarrow}\ {\isacharprime}{\kern0pt}a{\isachardoublequoteclose}\ \isakeywordTWO{where}\isanewline}%
\SNIP{definition:selectNamespace---2}{%
\ \ {\isachardoublequoteopen}select\isactrlsub N\isactrlsub a\isactrlsub m\isactrlsub e\isactrlsub s\isactrlsub p\isactrlsub a\isactrlsub c\isactrlsub e{\isasymI}{\isasymD}\ f\ {\isasymequiv}\ {\isacharparenleft}{\kern0pt}{\isasymlambda}\ X{\isacharcolon}{\kern0pt}{\isacharcolon}{\kern0pt}{\isasymT}\isactrlsub N\isactrlsub a\isactrlsub m\isactrlsub e\isactrlsub s\isactrlsub p\isactrlsub a\isactrlsub c\isactrlsub e{\isachardot}{\kern0pt}\isanewline}%
\SNIP{definition:selectNamespace---3}{%
\ \ \ \ \ \ case\ X\ of\isanewline}%
\SNIP{definition:selectNamespace---4}{%
\ \ \ \ \ \ \ \ {\isacharparenleft}{\kern0pt}mk\isactrlsub N\isactrlsub a\isactrlsub m\isactrlsub e\isactrlsub s\isactrlsub p\isactrlsub a\isactrlsub c\isactrlsub e\ {\isacharparenleft}{\kern0pt}{\isacharunderscore}{\kern0pt}{\isacharcolon}{\kern0pt}{\isacharcolon}{\kern0pt}oid{\isacharparenright}{\kern0pt}\ {\isasymbottom}\ {\isacharunderscore}{\kern0pt}\ {\isacharunderscore}{\kern0pt}{\isacharparenright}{\kern0pt}\ \ \ {\isasymRightarrow}\ null\ {\isacharbar}{\kern0pt}\isanewline}%
\SNIP{definition:selectNamespace---5}{%
\ \ \ \ \ \ \ \ {\isacharparenleft}{\kern0pt}mk\isactrlsub N\isactrlsub a\isactrlsub m\isactrlsub e\isactrlsub s\isactrlsub p\isactrlsub a\isactrlsub c\isactrlsub e\ {\isacharparenleft}{\kern0pt}{\isacharunderscore}{\kern0pt}{\isacharcolon}{\kern0pt}{\isacharcolon}{\kern0pt}oid{\isacharparenright}{\kern0pt}\ {\isasymlfloor}mb{\isacharcolon}{\kern0pt}{\isacharcolon}{\kern0pt}string{\isasymrfloor}\ {\isacharunderscore}{\kern0pt}\ {\isacharunderscore}{\kern0pt}{\isacharparenright}{\kern0pt}\ {\isasymRightarrow}\isanewline}%
\SNIP{definition:selectNamespace---6}{%
\ \ \ \ \ \ \ \ \ \ f\ {\isacharparenleft}{\kern0pt}{\isasymlambda}\ {\isacharparenleft}{\kern0pt}x{\isacharcolon}{\kern0pt}{\isacharcolon}{\kern0pt}{\isacharprime}{\kern0pt}{\isasymalpha}{\isacharparenright}{\kern0pt}\ {\isacharparenleft}{\kern0pt}{\isacharunderscore}{\kern0pt}{\isacharcolon}{\kern0pt}{\isacharcolon}{\kern0pt}{\isacharprime}{\kern0pt}{\isasymbeta}{\isacharparenright}{\kern0pt}{\isachardot}{\kern0pt}\ {\isasymlfloor}{\isasymlfloor}x{\isasymrfloor}{\isasymrfloor}{\isacharparenright}{\kern0pt}\ mb{\isacharparenright}{\kern0pt}{\isachardoublequoteclose}}%
\SNIP{definition:selectNamespace-----0}{%
\setisabellecontext{Brake{\isacharunderscore}{\kern0pt}System}%
\isakeywordONE{definition}\isamarkupfalse%
\ select\isactrlsub N\isactrlsub a\isactrlsub m\isactrlsub e\isactrlsub s\isactrlsub p\isactrlsub a\isactrlsub c\isactrlsub e{\isasymN}{\isasymA}{\isasymM}{\isasymE}\ {\isacharcolon}{\kern0pt}{\isacharcolon}{\kern0pt}\ {\isachardoublequoteopen}{\isacharparenleft}{\kern0pt}{\isacharparenleft}{\kern0pt}{\isacharprime}{\kern0pt}{\isasymalpha}\ {\isasymRightarrow}\ {\isacharprime}{\kern0pt}{\isasymbeta}\ {\isasymRightarrow}\ {\isasymlangle}{\isasymlangle}{\isacharprime}{\kern0pt}{\isasymalpha}{\isasymrangle}\isactrlsub {\isasymbottom}{\isasymrangle}\isactrlsub {\isasymbottom}{\isacharparenright}{\kern0pt}\ {\isasymRightarrow}\isanewline}%
\SNIP{definition:selectNamespace-----1}{%
\ \ \ \ \ \ \ \ \ \ \ \ \ \ \ \ \ \ \ \ \ \ \ \ \ \ \ \ \ \ \ \ \ \ \ \ \ \ \ \ string\ {\isasymRightarrow}\ {\isacharprime}{\kern0pt}a{\isacharcolon}{\kern0pt}{\isacharcolon}{\kern0pt}null{\isacharparenright}{\kern0pt}\ {\isasymRightarrow}\isanewline}%
\SNIP{definition:selectNamespace-----2}{%
\ \ \ \ \ \ \ \ \ \ \ \ \ \ \ \ \ \ \ \ \ \ \ \ \ \ \ \ \ \ \ \ \ \ \ \ \ \ {\isasymT}\isactrlsub N\isactrlsub a\isactrlsub m\isactrlsub e\isactrlsub s\isactrlsub p\isactrlsub a\isactrlsub c\isactrlsub e\ {\isasymRightarrow}\ {\isacharprime}{\kern0pt}a{\isachardoublequoteclose}\ \isakeywordTWO{where}\isanewline}%
\SNIP{definition:selectNamespace-----3}{%
\ \ {\isachardoublequoteopen}select\isactrlsub N\isactrlsub a\isactrlsub m\isactrlsub e\isactrlsub s\isactrlsub p\isactrlsub a\isactrlsub c\isactrlsub e{\isasymN}{\isasymA}{\isasymM}{\isasymE}\ f\ {\isasymequiv}\ {\isacharparenleft}{\kern0pt}{\isasymlambda}\ X{\isacharcolon}{\kern0pt}{\isacharcolon}{\kern0pt}{\isasymT}\isactrlsub N\isactrlsub a\isactrlsub m\isactrlsub e\isactrlsub s\isactrlsub p\isactrlsub a\isactrlsub c\isactrlsub e{\isachardot}{\kern0pt}\isanewline}%
\SNIP{definition:selectNamespace-----4}{%
\ \ \ \ \ \ case\ X\ of\isanewline}%
\SNIP{definition:selectNamespace-----5}{%
\ \ \ \ \ \ \ \ {\isacharparenleft}{\kern0pt}mk\isactrlsub N\isactrlsub a\isactrlsub m\isactrlsub e\isactrlsub s\isactrlsub p\isactrlsub a\isactrlsub c\isactrlsub e\ {\isacharparenleft}{\kern0pt}{\isacharunderscore}{\kern0pt}{\isacharcolon}{\kern0pt}{\isacharcolon}{\kern0pt}oid{\isacharparenright}{\kern0pt}\ {\isacharunderscore}{\kern0pt}\ {\isasymbottom}\ {\isacharunderscore}{\kern0pt}{\isacharparenright}{\kern0pt}\ \ \ {\isasymRightarrow}\ null\ {\isacharbar}{\kern0pt}\isanewline}%
\SNIP{definition:selectNamespace-----6}{%
\ \ \ \ \ \ \ \ {\isacharparenleft}{\kern0pt}mk\isactrlsub N\isactrlsub a\isactrlsub m\isactrlsub e\isactrlsub s\isactrlsub p\isactrlsub a\isactrlsub c\isactrlsub e\ {\isacharparenleft}{\kern0pt}{\isacharunderscore}{\kern0pt}{\isacharcolon}{\kern0pt}{\isacharcolon}{\kern0pt}oid{\isacharparenright}{\kern0pt}\ {\isacharunderscore}{\kern0pt}\ {\isasymlfloor}mb{\isacharcolon}{\kern0pt}{\isacharcolon}{\kern0pt}string{\isasymrfloor}\ {\isacharunderscore}{\kern0pt}{\isacharparenright}{\kern0pt}\ {\isasymRightarrow}\isanewline}%
\SNIP{definition:selectNamespace-----7}{%
\ \ \ \ \ \ \ \ \ \ f\ {\isacharparenleft}{\kern0pt}{\isasymlambda}\ {\isacharparenleft}{\kern0pt}x{\isacharcolon}{\kern0pt}{\isacharcolon}{\kern0pt}{\isacharprime}{\kern0pt}{\isasymalpha}{\isacharparenright}{\kern0pt}\ {\isacharparenleft}{\kern0pt}{\isacharunderscore}{\kern0pt}{\isacharcolon}{\kern0pt}{\isacharcolon}{\kern0pt}{\isacharprime}{\kern0pt}{\isasymbeta}{\isacharparenright}{\kern0pt}{\isachardot}{\kern0pt}\ {\isasymlfloor}{\isasymlfloor}x{\isasymrfloor}{\isasymrfloor}{\isacharparenright}{\kern0pt}\ mb{\isacharparenright}{\kern0pt}{\isachardoublequoteclose}}%
\SNIP{definition:selectNamespace------------0}{%
\setisabellecontext{Brake{\isacharunderscore}{\kern0pt}System}%
\isakeywordONE{definition}\isamarkupfalse%
\ select\isactrlsub N\isactrlsub a\isactrlsub m\isactrlsub e\isactrlsub s\isactrlsub p\isactrlsub a\isactrlsub c\isactrlsub e{\isasymD}{\isasymE}{\isasymS}{\isasymC}{\isasymR}{\isasymI}{\isasymP}{\isasymT}{\isasymI}{\isasymO}{\isasymN}\ {\isacharcolon}{\kern0pt}{\isacharcolon}{\kern0pt}\ {\isachardoublequoteopen}{\isacharparenleft}{\kern0pt}{\isacharparenleft}{\kern0pt}{\isacharprime}{\kern0pt}{\isasymalpha}\ {\isasymRightarrow}\ {\isacharprime}{\kern0pt}{\isasymbeta}\ {\isasymRightarrow}\ {\isasymlangle}{\isasymlangle}{\isacharprime}{\kern0pt}{\isasymalpha}{\isasymrangle}\isactrlsub {\isasymbottom}{\isasymrangle}\isactrlsub {\isasymbottom}{\isacharparenright}{\kern0pt}\ {\isasymRightarrow}\isanewline}%
\SNIP{definition:selectNamespace------------1}{%
\ \ \ \ \ \ \ \ \ \ \ \ \ \ \ \ \ \ \ \ \ \ \ \ \ \ \ \ \ \ \ \ \ \ \ \ \ \ \ \ \ \ \ \ \ \ \ \ string\ {\isasymRightarrow}\ {\isacharprime}{\kern0pt}a{\isacharcolon}{\kern0pt}{\isacharcolon}{\kern0pt}null{\isacharparenright}{\kern0pt}\ {\isasymRightarrow}\isanewline}%
\SNIP{definition:selectNamespace------------2}{%
\ \ \ \ \ \ \ \ \ \ \ \ \ \ \ \ \ \ \ \ \ \ \ \ \ \ \ \ \ \ \ \ \ \ \ \ \ \ \ \ \ \ \ \ \ \ {\isasymT}\isactrlsub N\isactrlsub a\isactrlsub m\isactrlsub e\isactrlsub s\isactrlsub p\isactrlsub a\isactrlsub c\isactrlsub e\ {\isasymRightarrow}\ {\isacharprime}{\kern0pt}a{\isachardoublequoteclose}\ \isakeywordTWO{where}\isanewline}%
\SNIP{definition:selectNamespace------------3}{%
\ \ {\isachardoublequoteopen}select\isactrlsub N\isactrlsub a\isactrlsub m\isactrlsub e\isactrlsub s\isactrlsub p\isactrlsub a\isactrlsub c\isactrlsub e{\isasymD}{\isasymE}{\isasymS}{\isasymC}{\isasymR}{\isasymI}{\isasymP}{\isasymT}{\isasymI}{\isasymO}{\isasymN}\ f\ {\isasymequiv}\ {\isacharparenleft}{\kern0pt}{\isasymlambda}\ X{\isacharcolon}{\kern0pt}{\isacharcolon}{\kern0pt}{\isasymT}\isactrlsub N\isactrlsub a\isactrlsub m\isactrlsub e\isactrlsub s\isactrlsub p\isactrlsub a\isactrlsub c\isactrlsub e{\isachardot}{\kern0pt}\isanewline}%
\SNIP{definition:selectNamespace------------4}{%
\ \ \ \ \ \ case\ X\ of\isanewline}%
\SNIP{definition:selectNamespace------------5}{%
\ \ \ \ \ \ \ \ {\isacharparenleft}{\kern0pt}mk\isactrlsub N\isactrlsub a\isactrlsub m\isactrlsub e\isactrlsub s\isactrlsub p\isactrlsub a\isactrlsub c\isactrlsub e\ {\isacharparenleft}{\kern0pt}{\isacharunderscore}{\kern0pt}{\isacharcolon}{\kern0pt}{\isacharcolon}{\kern0pt}oid{\isacharparenright}{\kern0pt}\ {\isacharunderscore}{\kern0pt}\ {\isacharunderscore}{\kern0pt}\ {\isasymbottom}{\isacharparenright}{\kern0pt}\ \ \ {\isasymRightarrow}\ null\ {\isacharbar}{\kern0pt}\isanewline}%
\SNIP{definition:selectNamespace------------6}{%
\ \ \ \ \ \ \ \ {\isacharparenleft}{\kern0pt}mk\isactrlsub N\isactrlsub a\isactrlsub m\isactrlsub e\isactrlsub s\isactrlsub p\isactrlsub a\isactrlsub c\isactrlsub e\ {\isacharparenleft}{\kern0pt}{\isacharunderscore}{\kern0pt}{\isacharcolon}{\kern0pt}{\isacharcolon}{\kern0pt}oid{\isacharparenright}{\kern0pt}\ {\isacharunderscore}{\kern0pt}\ {\isacharunderscore}{\kern0pt}\ {\isasymlfloor}mb{\isacharcolon}{\kern0pt}{\isacharcolon}{\kern0pt}string{\isasymrfloor}{\isacharparenright}{\kern0pt}\ {\isasymRightarrow}\isanewline}%
\SNIP{definition:selectNamespace------------7}{%
\ \ \ \ \ \ \ \ \ \ f\ {\isacharparenleft}{\kern0pt}{\isasymlambda}\ {\isacharparenleft}{\kern0pt}x{\isacharcolon}{\kern0pt}{\isacharcolon}{\kern0pt}{\isacharprime}{\kern0pt}{\isasymalpha}{\isacharparenright}{\kern0pt}\ {\isacharparenleft}{\kern0pt}{\isacharunderscore}{\kern0pt}{\isacharcolon}{\kern0pt}{\isacharcolon}{\kern0pt}{\isacharprime}{\kern0pt}{\isasymbeta}{\isacharparenright}{\kern0pt}{\isachardot}{\kern0pt}\ {\isasymlfloor}{\isasymlfloor}x{\isasymrfloor}{\isasymrfloor}{\isacharparenright}{\kern0pt}\ mb{\isacharparenright}{\kern0pt}{\isachardoublequoteclose}}%
\SNIP{text:7a8672-0}{%
\setisabellecontext{Brake{\isacharunderscore}{\kern0pt}System}%
Namespace's containment association {\isasymP}{\isasymA}{\isasymR}{\isasymA}{\isasymM}{\isasymE}{\isasymT}{\isasymE}{\isasymR}{\isasymS} to Parameter\isamarkuptrue%
}%
\SNIP{definition:selectNamespace-----------0}{%
\setisabellecontext{Brake{\isacharunderscore}{\kern0pt}System}%
\isakeywordONE{definition}\isamarkupfalse%
\ select\isactrlsub N\isactrlsub a\isactrlsub m\isactrlsub e\isactrlsub s\isactrlsub p\isactrlsub a\isactrlsub c\isactrlsub e{\isasymP}{\isasymA}{\isasymR}{\isasymA}{\isasymM}{\isasymE}{\isasymT}{\isasymE}{\isasymR}{\isasymS}\ {\isacharcolon}{\kern0pt}{\isacharcolon}{\kern0pt}\ {\isachardoublequoteopen}{\isacharparenleft}{\kern0pt}{\isacharparenleft}{\kern0pt}{\isacharprime}{\kern0pt}{\isasymalpha}\ {\isasymRightarrow}\ {\isacharprime}{\kern0pt}{\isasymbeta}\ {\isasymRightarrow}\ {\isasymlangle}{\isasymlangle}{\isacharprime}{\kern0pt}{\isasymalpha}{\isasymrangle}\isactrlsub {\isasymbottom}{\isasymrangle}\isactrlsub {\isasymbottom}{\isacharparenright}{\kern0pt}\ {\isasymRightarrow}\isanewline}%
\SNIP{definition:selectNamespace-----------1}{%
\ \ \ \ \ \ \ \ \ \ \ \ \ \ \ \ \ \ \ \ \ \ \ \ \ \ \ \ \ \ \ \ \ \ \ \ \ \ \ \ \ \ \ \ \ \ \ \ {\isacharprime}{\kern0pt}b\ {\isasymRightarrow}\ {\isacharparenleft}{\kern0pt}{\isacharprime}{\kern0pt}{\isasymAA}{\isacharcomma}{\kern0pt}{\isacharprime}{\kern0pt}a{\isacharcolon}{\kern0pt}{\isacharcolon}{\kern0pt}null{\isacharparenright}{\kern0pt}\ val{\isacharparenright}{\kern0pt}\ {\isasymRightarrow}\isanewline}%
\SNIP{definition:selectNamespace-----------2}{%
\ \ \ \ \ \ \ \ \ \ \ \ \ \ \ \ \ \ \ \ \ \ \ \ \ \ \ \ \ \ \ \ \ \ \ \ \ \ \ \ \ \ \ \ \ \ {\isacharprime}{\kern0pt}b\ list\ {\isasymRightarrow}\ {\isacharparenleft}{\kern0pt}{\isacharprime}{\kern0pt}{\isasymAA}{\isacharcomma}{\kern0pt}{\isacharprime}{\kern0pt}a{\isacharparenright}{\kern0pt}\ Set{\isachardoublequoteclose}\ \isakeywordTWO{where}\isanewline}%
\SNIP{definition:selectNamespace-----------3}{%
\ \ {\isachardoublequoteopen}select\isactrlsub N\isactrlsub a\isactrlsub m\isactrlsub e\isactrlsub s\isactrlsub p\isactrlsub a\isactrlsub c\isactrlsub e{\isasymP}{\isasymA}{\isasymR}{\isasymA}{\isasymM}{\isasymE}{\isasymT}{\isasymE}{\isasymR}{\isasymS}\ f\ {\isasymequiv}\ select{\isacharunderscore}{\kern0pt}object\isactrlsub S\isactrlsub e\isactrlsub t\ {\isacharparenleft}{\kern0pt}f\ {\isacharparenleft}{\kern0pt}{\isasymlambda}\ {\isacharparenleft}{\kern0pt}x{\isacharcolon}{\kern0pt}{\isacharcolon}{\kern0pt}{\isacharprime}{\kern0pt}{\isasymalpha}{\isacharparenright}{\kern0pt}\ {\isacharparenleft}{\kern0pt}{\isacharunderscore}{\kern0pt}{\isacharcolon}{\kern0pt}{\isacharcolon}{\kern0pt}{\isacharprime}{\kern0pt}{\isasymbeta}{\isacharparenright}{\kern0pt}{\isachardot}{\kern0pt}\ {\isasymlfloor}{\isasymlfloor}x{\isasymrfloor}{\isasymrfloor}{\isacharparenright}{\kern0pt}{\isacharparenright}{\kern0pt}{\isachardoublequoteclose}}%
\SNIP{definition:selectNumericParameter---0}{%
\setisabellecontext{Brake{\isacharunderscore}{\kern0pt}System}%
\isakeywordONE{definition}\isamarkupfalse%
\ select\isactrlsub N\isactrlsub u\isactrlsub m\isactrlsub e\isactrlsub r\isactrlsub i\isactrlsub c\isactrlsub P\isactrlsub a\isactrlsub r\isactrlsub a\isactrlsub m\isactrlsub e\isactrlsub t\isactrlsub e\isactrlsub r{\isasymI}{\isasymD}\ {\isacharcolon}{\kern0pt}{\isacharcolon}{\kern0pt}\ {\isachardoublequoteopen}{\isacharparenleft}{\kern0pt}{\isacharparenleft}{\kern0pt}{\isacharprime}{\kern0pt}{\isasymalpha}\ {\isasymRightarrow}\ {\isacharprime}{\kern0pt}{\isasymbeta}\ {\isasymRightarrow}\ {\isasymlangle}{\isasymlangle}{\isacharprime}{\kern0pt}{\isasymalpha}{\isasymrangle}\isactrlsub {\isasymbottom}{\isasymrangle}\isactrlsub {\isasymbottom}{\isacharparenright}{\kern0pt}\ {\isasymRightarrow}\isanewline}%
\SNIP{definition:selectNumericParameter---1}{%
\ \ \ \ \ \ \ \ \ \ \ \ \ \ \ \ \ \ \ \ \ \ \ \ \ \ \ \ \ \ \ \ \ \ \ \ \ \ \ \ \ \ string\ {\isasymRightarrow}\ {\isacharprime}{\kern0pt}a{\isacharcolon}{\kern0pt}{\isacharcolon}{\kern0pt}null{\isacharparenright}{\kern0pt}\ {\isasymRightarrow}\isanewline}%
\SNIP{definition:selectNumericParameter---2}{%
\ \ \ \ \ \ \ \ \ \ \ \ \ \ \ \ \ \ \ \ \ \ \ \ \ \ \ \ \ \ \ \ \ \ \ \ \ \ \ \ {\isasymT}\isactrlsub N\isactrlsub u\isactrlsub m\isactrlsub e\isactrlsub r\isactrlsub i\isactrlsub c\isactrlsub P\isactrlsub a\isactrlsub r\isactrlsub a\isactrlsub m\isactrlsub e\isactrlsub t\isactrlsub e\isactrlsub r\ {\isasymRightarrow}\ {\isacharprime}{\kern0pt}a{\isachardoublequoteclose}\ \isakeywordTWO{where}\isanewline}%
\SNIP{definition:selectNumericParameter---3}{%
\ \ {\isachardoublequoteopen}select\isactrlsub N\isactrlsub u\isactrlsub m\isactrlsub e\isactrlsub r\isactrlsub i\isactrlsub c\isactrlsub P\isactrlsub a\isactrlsub r\isactrlsub a\isactrlsub m\isactrlsub e\isactrlsub t\isactrlsub e\isactrlsub r{\isasymI}{\isasymD}\ f\ {\isasymequiv}\ {\isacharparenleft}{\kern0pt}{\isasymlambda}\ X{\isacharcolon}{\kern0pt}{\isacharcolon}{\kern0pt}{\isasymT}\isactrlsub N\isactrlsub u\isactrlsub m\isactrlsub e\isactrlsub r\isactrlsub i\isactrlsub c\isactrlsub P\isactrlsub a\isactrlsub r\isactrlsub a\isactrlsub m\isactrlsub e\isactrlsub t\isactrlsub e\isactrlsub r{\isachardot}{\kern0pt}\isanewline}%
\SNIP{definition:selectNumericParameter---4}{%
\ \ \ \ \ \ case\ X\ of\isanewline}%
\SNIP{definition:selectNumericParameter---5}{%
\ \ \ \ \ \ \ \ {\isacharparenleft}{\kern0pt}mk\isactrlsub N\isactrlsub u\isactrlsub m\isactrlsub e\isactrlsub r\isactrlsub i\isactrlsub c\isactrlsub P\isactrlsub a\isactrlsub r\isactrlsub a\isactrlsub m\isactrlsub e\isactrlsub t\isactrlsub e\isactrlsub r\ {\isacharparenleft}{\kern0pt}{\isacharunderscore}{\kern0pt}{\isacharcolon}{\kern0pt}{\isacharcolon}{\kern0pt}oid{\isacharparenright}{\kern0pt}\ {\isasymbottom}\ {\isacharunderscore}{\kern0pt}\ {\isacharunderscore}{\kern0pt}\ {\isacharunderscore}{\kern0pt}\ {\isacharunderscore}{\kern0pt}{\isacharparenright}{\kern0pt}\ \ \ {\isasymRightarrow}\ null\ {\isacharbar}{\kern0pt}\isanewline}%
\SNIP{definition:selectNumericParameter---6}{%
\ \ \ \ \ \ \ \ {\isacharparenleft}{\kern0pt}mk\isactrlsub N\isactrlsub u\isactrlsub m\isactrlsub e\isactrlsub r\isactrlsub i\isactrlsub c\isactrlsub P\isactrlsub a\isactrlsub r\isactrlsub a\isactrlsub m\isactrlsub e\isactrlsub t\isactrlsub e\isactrlsub r\ {\isacharparenleft}{\kern0pt}{\isacharunderscore}{\kern0pt}{\isacharcolon}{\kern0pt}{\isacharcolon}{\kern0pt}oid{\isacharparenright}{\kern0pt}\ {\isasymlfloor}mb{\isacharcolon}{\kern0pt}{\isacharcolon}{\kern0pt}string{\isasymrfloor}\ {\isacharunderscore}{\kern0pt}\ {\isacharunderscore}{\kern0pt}\ {\isacharunderscore}{\kern0pt}\ {\isacharunderscore}{\kern0pt}{\isacharparenright}{\kern0pt}\ {\isasymRightarrow}\isanewline}%
\SNIP{definition:selectNumericParameter---7}{%
\ \ \ \ \ \ \ \ \ \ f\ {\isacharparenleft}{\kern0pt}{\isasymlambda}\ {\isacharparenleft}{\kern0pt}x{\isacharcolon}{\kern0pt}{\isacharcolon}{\kern0pt}{\isacharprime}{\kern0pt}{\isasymalpha}{\isacharparenright}{\kern0pt}\ {\isacharparenleft}{\kern0pt}{\isacharunderscore}{\kern0pt}{\isacharcolon}{\kern0pt}{\isacharcolon}{\kern0pt}{\isacharprime}{\kern0pt}{\isasymbeta}{\isacharparenright}{\kern0pt}{\isachardot}{\kern0pt}\ {\isasymlfloor}{\isasymlfloor}x{\isasymrfloor}{\isasymrfloor}{\isacharparenright}{\kern0pt}\ mb{\isacharparenright}{\kern0pt}{\isachardoublequoteclose}}%
\SNIP{definition:selectNumericParameter-----0}{%
\setisabellecontext{Brake{\isacharunderscore}{\kern0pt}System}%
\isakeywordONE{definition}\isamarkupfalse%
\ select\isactrlsub N\isactrlsub u\isactrlsub m\isactrlsub e\isactrlsub r\isactrlsub i\isactrlsub c\isactrlsub P\isactrlsub a\isactrlsub r\isactrlsub a\isactrlsub m\isactrlsub e\isactrlsub t\isactrlsub e\isactrlsub r{\isasymN}{\isasymA}{\isasymM}{\isasymE}\ {\isacharcolon}{\kern0pt}{\isacharcolon}{\kern0pt}\ {\isachardoublequoteopen}{\isacharparenleft}{\kern0pt}{\isacharparenleft}{\kern0pt}{\isacharprime}{\kern0pt}{\isasymalpha}\ {\isasymRightarrow}\ {\isacharprime}{\kern0pt}{\isasymbeta}\ {\isasymRightarrow}\ {\isasymlangle}{\isasymlangle}{\isacharprime}{\kern0pt}{\isasymalpha}{\isasymrangle}\isactrlsub {\isasymbottom}{\isasymrangle}\isactrlsub {\isasymbottom}{\isacharparenright}{\kern0pt}\ {\isasymRightarrow}\isanewline}%
\SNIP{definition:selectNumericParameter-----1}{%
\ \ \ \ \ \ \ \ \ \ \ \ \ \ \ \ \ \ \ \ \ \ \ \ \ \ \ \ \ \ \ \ \ \ \ \ \ \ \ \ \ \ \ \ \ \ string\ {\isasymRightarrow}\ {\isacharprime}{\kern0pt}a{\isacharcolon}{\kern0pt}{\isacharcolon}{\kern0pt}null{\isacharparenright}{\kern0pt}\ {\isasymRightarrow}\isanewline}%
\SNIP{definition:selectNumericParameter-----2}{%
\ \ \ \ \ \ \ \ \ \ \ \ \ \ \ \ \ \ \ \ \ \ \ \ \ \ \ \ \ \ \ \ \ \ \ \ \ \ \ \ \ \ \ \ {\isasymT}\isactrlsub N\isactrlsub u\isactrlsub m\isactrlsub e\isactrlsub r\isactrlsub i\isactrlsub c\isactrlsub P\isactrlsub a\isactrlsub r\isactrlsub a\isactrlsub m\isactrlsub e\isactrlsub t\isactrlsub e\isactrlsub r\ {\isasymRightarrow}\ {\isacharprime}{\kern0pt}a{\isachardoublequoteclose}\ \isakeywordTWO{where}\isanewline}%
\SNIP{definition:selectNumericParameter-----3}{%
\ \ {\isachardoublequoteopen}select\isactrlsub N\isactrlsub u\isactrlsub m\isactrlsub e\isactrlsub r\isactrlsub i\isactrlsub c\isactrlsub P\isactrlsub a\isactrlsub r\isactrlsub a\isactrlsub m\isactrlsub e\isactrlsub t\isactrlsub e\isactrlsub r{\isasymN}{\isasymA}{\isasymM}{\isasymE}\ f\ {\isasymequiv}\ {\isacharparenleft}{\kern0pt}{\isasymlambda}\ X{\isacharcolon}{\kern0pt}{\isacharcolon}{\kern0pt}{\isasymT}\isactrlsub N\isactrlsub u\isactrlsub m\isactrlsub e\isactrlsub r\isactrlsub i\isactrlsub c\isactrlsub P\isactrlsub a\isactrlsub r\isactrlsub a\isactrlsub m\isactrlsub e\isactrlsub t\isactrlsub e\isactrlsub r{\isachardot}{\kern0pt}\isanewline}%
\SNIP{definition:selectNumericParameter-----4}{%
\ \ \ \ \ \ case\ X\ of\isanewline}%
\SNIP{definition:selectNumericParameter-----5}{%
\ \ \ \ \ \ \ \ {\isacharparenleft}{\kern0pt}mk\isactrlsub N\isactrlsub u\isactrlsub m\isactrlsub e\isactrlsub r\isactrlsub i\isactrlsub c\isactrlsub P\isactrlsub a\isactrlsub r\isactrlsub a\isactrlsub m\isactrlsub e\isactrlsub t\isactrlsub e\isactrlsub r\ {\isacharparenleft}{\kern0pt}{\isacharunderscore}{\kern0pt}{\isacharcolon}{\kern0pt}{\isacharcolon}{\kern0pt}oid{\isacharparenright}{\kern0pt}\ {\isacharunderscore}{\kern0pt}\ {\isasymbottom}\ {\isacharunderscore}{\kern0pt}\ {\isacharunderscore}{\kern0pt}\ {\isacharunderscore}{\kern0pt}{\isacharparenright}{\kern0pt}\ \ \ {\isasymRightarrow}\ null\ {\isacharbar}{\kern0pt}\isanewline}%
\SNIP{definition:selectNumericParameter-----6}{%
\ \ \ \ \ \ \ \ {\isacharparenleft}{\kern0pt}mk\isactrlsub N\isactrlsub u\isactrlsub m\isactrlsub e\isactrlsub r\isactrlsub i\isactrlsub c\isactrlsub P\isactrlsub a\isactrlsub r\isactrlsub a\isactrlsub m\isactrlsub e\isactrlsub t\isactrlsub e\isactrlsub r\ {\isacharparenleft}{\kern0pt}{\isacharunderscore}{\kern0pt}{\isacharcolon}{\kern0pt}{\isacharcolon}{\kern0pt}oid{\isacharparenright}{\kern0pt}\ {\isacharunderscore}{\kern0pt}\ {\isasymlfloor}mb{\isacharcolon}{\kern0pt}{\isacharcolon}{\kern0pt}string{\isasymrfloor}\ {\isacharunderscore}{\kern0pt}\ {\isacharunderscore}{\kern0pt}\ {\isacharunderscore}{\kern0pt}{\isacharparenright}{\kern0pt}\ {\isasymRightarrow}\isanewline}%
\SNIP{definition:selectNumericParameter-----7}{%
\ \ \ \ \ \ \ \ \ \ f\ {\isacharparenleft}{\kern0pt}{\isasymlambda}\ {\isacharparenleft}{\kern0pt}x{\isacharcolon}{\kern0pt}{\isacharcolon}{\kern0pt}{\isacharprime}{\kern0pt}{\isasymalpha}{\isacharparenright}{\kern0pt}\ {\isacharparenleft}{\kern0pt}{\isacharunderscore}{\kern0pt}{\isacharcolon}{\kern0pt}{\isacharcolon}{\kern0pt}{\isacharprime}{\kern0pt}{\isasymbeta}{\isacharparenright}{\kern0pt}{\isachardot}{\kern0pt}\ {\isasymlfloor}{\isasymlfloor}x{\isasymrfloor}{\isasymrfloor}{\isacharparenright}{\kern0pt}\ mb{\isacharparenright}{\kern0pt}{\isachardoublequoteclose}}%
\SNIP{definition:selectNumericParameter------------0}{%
\setisabellecontext{Brake{\isacharunderscore}{\kern0pt}System}%
\isakeywordONE{definition}\isamarkupfalse%
\ select\isactrlsub N\isactrlsub u\isactrlsub m\isactrlsub e\isactrlsub r\isactrlsub i\isactrlsub c\isactrlsub P\isactrlsub a\isactrlsub r\isactrlsub a\isactrlsub m\isactrlsub e\isactrlsub t\isactrlsub e\isactrlsub r{\isasymD}{\isasymE}{\isasymS}{\isasymC}{\isasymR}{\isasymI}{\isasymP}{\isasymT}{\isasymI}{\isasymO}{\isasymN}\ {\isacharcolon}{\kern0pt}{\isacharcolon}{\kern0pt}\ {\isachardoublequoteopen}{\isacharparenleft}{\kern0pt}{\isacharparenleft}{\kern0pt}{\isacharprime}{\kern0pt}{\isasymalpha}\ {\isasymRightarrow}\ {\isacharprime}{\kern0pt}{\isasymbeta}\ {\isasymRightarrow}\ {\isasymlangle}{\isasymlangle}{\isacharprime}{\kern0pt}{\isasymalpha}{\isasymrangle}\isactrlsub {\isasymbottom}{\isasymrangle}\isactrlsub {\isasymbottom}{\isacharparenright}{\kern0pt}\ {\isasymRightarrow}\isanewline}%
\SNIP{definition:selectNumericParameter------------1}{%
\ \ \ \ \ \ \ \ \ \ \ \ \ \ \ \ \ \ \ \ \ \ \ \ \ \ \ \ \ \ \ \ \ \ \ \ \ \ \ \ \ \ \ \ \ \ \ \ \ \ \ \ string\ {\isasymRightarrow}\ {\isacharprime}{\kern0pt}a{\isacharcolon}{\kern0pt}{\isacharcolon}{\kern0pt}null{\isacharparenright}{\kern0pt}\ {\isasymRightarrow}\isanewline}%
\SNIP{definition:selectNumericParameter------------2}{%
\ \ \ \ \ \ \ \ \ \ \ \ \ \ \ \ \ \ \ \ \ \ \ \ \ \ \ \ \ \ \ \ \ \ \ \ \ \ \ \ \ \ \ \ \ \ \ \ \ \ {\isasymT}\isactrlsub N\isactrlsub u\isactrlsub m\isactrlsub e\isactrlsub r\isactrlsub i\isactrlsub c\isactrlsub P\isactrlsub a\isactrlsub r\isactrlsub a\isactrlsub m\isactrlsub e\isactrlsub t\isactrlsub e\isactrlsub r\ {\isasymRightarrow}\ {\isacharprime}{\kern0pt}a{\isachardoublequoteclose}\ \isakeywordTWO{where}\isanewline}%
\SNIP{definition:selectNumericParameter------------3}{%
\ \ {\isachardoublequoteopen}select\isactrlsub N\isactrlsub u\isactrlsub m\isactrlsub e\isactrlsub r\isactrlsub i\isactrlsub c\isactrlsub P\isactrlsub a\isactrlsub r\isactrlsub a\isactrlsub m\isactrlsub e\isactrlsub t\isactrlsub e\isactrlsub r{\isasymD}{\isasymE}{\isasymS}{\isasymC}{\isasymR}{\isasymI}{\isasymP}{\isasymT}{\isasymI}{\isasymO}{\isasymN}\ f\ {\isasymequiv}\ {\isacharparenleft}{\kern0pt}{\isasymlambda}\ X{\isacharcolon}{\kern0pt}{\isacharcolon}{\kern0pt}{\isasymT}\isactrlsub N\isactrlsub u\isactrlsub m\isactrlsub e\isactrlsub r\isactrlsub i\isactrlsub c\isactrlsub P\isactrlsub a\isactrlsub r\isactrlsub a\isactrlsub m\isactrlsub e\isactrlsub t\isactrlsub e\isactrlsub r{\isachardot}{\kern0pt}\isanewline}%
\SNIP{definition:selectNumericParameter------------4}{%
\ \ \ \ \ \ case\ X\ of\isanewline}%
\SNIP{definition:selectNumericParameter------------5}{%
\ \ \ \ \ \ \ \ {\isacharparenleft}{\kern0pt}mk\isactrlsub N\isactrlsub u\isactrlsub m\isactrlsub e\isactrlsub r\isactrlsub i\isactrlsub c\isactrlsub P\isactrlsub a\isactrlsub r\isactrlsub a\isactrlsub m\isactrlsub e\isactrlsub t\isactrlsub e\isactrlsub r\ {\isacharparenleft}{\kern0pt}{\isacharunderscore}{\kern0pt}{\isacharcolon}{\kern0pt}{\isacharcolon}{\kern0pt}oid{\isacharparenright}{\kern0pt}\ {\isacharunderscore}{\kern0pt}\ {\isacharunderscore}{\kern0pt}\ {\isasymbottom}\ {\isacharunderscore}{\kern0pt}\ {\isacharunderscore}{\kern0pt}{\isacharparenright}{\kern0pt}\ \ \ {\isasymRightarrow}\ null\ {\isacharbar}{\kern0pt}\isanewline}%
\SNIP{definition:selectNumericParameter------------6}{%
\ \ \ \ \ \ \ \ {\isacharparenleft}{\kern0pt}mk\isactrlsub N\isactrlsub u\isactrlsub m\isactrlsub e\isactrlsub r\isactrlsub i\isactrlsub c\isactrlsub P\isactrlsub a\isactrlsub r\isactrlsub a\isactrlsub m\isactrlsub e\isactrlsub t\isactrlsub e\isactrlsub r\ {\isacharparenleft}{\kern0pt}{\isacharunderscore}{\kern0pt}{\isacharcolon}{\kern0pt}{\isacharcolon}{\kern0pt}oid{\isacharparenright}{\kern0pt}\ {\isacharunderscore}{\kern0pt}\ {\isacharunderscore}{\kern0pt}\ {\isasymlfloor}mb{\isacharcolon}{\kern0pt}{\isacharcolon}{\kern0pt}string{\isasymrfloor}\ {\isacharunderscore}{\kern0pt}\ {\isacharunderscore}{\kern0pt}{\isacharparenright}{\kern0pt}\ {\isasymRightarrow}\isanewline}%
\SNIP{definition:selectNumericParameter------------7}{%
\ \ \ \ \ \ \ \ \ \ f\ {\isacharparenleft}{\kern0pt}{\isasymlambda}\ {\isacharparenleft}{\kern0pt}x{\isacharcolon}{\kern0pt}{\isacharcolon}{\kern0pt}{\isacharprime}{\kern0pt}{\isasymalpha}{\isacharparenright}{\kern0pt}\ {\isacharparenleft}{\kern0pt}{\isacharunderscore}{\kern0pt}{\isacharcolon}{\kern0pt}{\isacharcolon}{\kern0pt}{\isacharprime}{\kern0pt}{\isasymbeta}{\isacharparenright}{\kern0pt}{\isachardot}{\kern0pt}\ {\isasymlfloor}{\isasymlfloor}x{\isasymrfloor}{\isasymrfloor}{\isacharparenright}{\kern0pt}\ mb{\isacharparenright}{\kern0pt}{\isachardoublequoteclose}}%
\SNIP{definition:selectNumericParameter------0}{%
\setisabellecontext{Brake{\isacharunderscore}{\kern0pt}System}%
\isakeywordONE{definition}\isamarkupfalse%
\ select\isactrlsub N\isactrlsub u\isactrlsub m\isactrlsub e\isactrlsub r\isactrlsub i\isactrlsub c\isactrlsub P\isactrlsub a\isactrlsub r\isactrlsub a\isactrlsub m\isactrlsub e\isactrlsub t\isactrlsub e\isactrlsub r{\isasymV}{\isasymA}{\isasymL}{\isasymU}{\isasymE}\ {\isacharcolon}{\kern0pt}{\isacharcolon}{\kern0pt}\ {\isachardoublequoteopen}{\isacharparenleft}{\kern0pt}{\isacharparenleft}{\kern0pt}{\isacharprime}{\kern0pt}{\isasymalpha}\ {\isasymRightarrow}\ {\isacharprime}{\kern0pt}{\isasymbeta}\ {\isasymRightarrow}\ {\isasymlangle}{\isasymlangle}{\isacharprime}{\kern0pt}{\isasymalpha}{\isasymrangle}\isactrlsub {\isasymbottom}{\isasymrangle}\isactrlsub {\isasymbottom}{\isacharparenright}{\kern0pt}\ {\isasymRightarrow}\isanewline}%
\SNIP{definition:selectNumericParameter------1}{%
\ \ \ \ \ \ \ \ \ \ \ \ \ \ \ \ \ \ \ \ \ \ \ \ \ \ \ \ \ \ \ \ \ \ \ \ \ \ \ \ \ \ \ \ \ \ real\ {\isasymRightarrow}\ {\isacharprime}{\kern0pt}a{\isacharcolon}{\kern0pt}{\isacharcolon}{\kern0pt}null{\isacharparenright}{\kern0pt}\ {\isasymRightarrow}\isanewline}%
\SNIP{definition:selectNumericParameter------2}{%
\ \ \ \ \ \ \ \ \ \ \ \ \ \ \ \ \ \ \ \ \ \ \ \ \ \ \ \ \ \ \ \ \ \ \ \ \ \ \ \ \ \ \ \ {\isasymT}\isactrlsub N\isactrlsub u\isactrlsub m\isactrlsub e\isactrlsub r\isactrlsub i\isactrlsub c\isactrlsub P\isactrlsub a\isactrlsub r\isactrlsub a\isactrlsub m\isactrlsub e\isactrlsub t\isactrlsub e\isactrlsub r\ {\isasymRightarrow}\ {\isacharprime}{\kern0pt}a{\isachardoublequoteclose}\ \isakeywordTWO{where}\isanewline}%
\SNIP{definition:selectNumericParameter------3}{%
\ \ {\isachardoublequoteopen}select\isactrlsub N\isactrlsub u\isactrlsub m\isactrlsub e\isactrlsub r\isactrlsub i\isactrlsub c\isactrlsub P\isactrlsub a\isactrlsub r\isactrlsub a\isactrlsub m\isactrlsub e\isactrlsub t\isactrlsub e\isactrlsub r{\isasymV}{\isasymA}{\isasymL}{\isasymU}{\isasymE}\ f\ {\isasymequiv}\ {\isacharparenleft}{\kern0pt}{\isasymlambda}\ X{\isacharcolon}{\kern0pt}{\isacharcolon}{\kern0pt}{\isasymT}\isactrlsub N\isactrlsub u\isactrlsub m\isactrlsub e\isactrlsub r\isactrlsub i\isactrlsub c\isactrlsub P\isactrlsub a\isactrlsub r\isactrlsub a\isactrlsub m\isactrlsub e\isactrlsub t\isactrlsub e\isactrlsub r{\isachardot}{\kern0pt}\isanewline}%
\SNIP{definition:selectNumericParameter------4}{%
\ \ \ \ \ \ case\ X\ of\isanewline}%
\SNIP{definition:selectNumericParameter------5}{%
\ \ \ \ \ \ \ \ {\isacharparenleft}{\kern0pt}mk\isactrlsub N\isactrlsub u\isactrlsub m\isactrlsub e\isactrlsub r\isactrlsub i\isactrlsub c\isactrlsub P\isactrlsub a\isactrlsub r\isactrlsub a\isactrlsub m\isactrlsub e\isactrlsub t\isactrlsub e\isactrlsub r\ {\isacharparenleft}{\kern0pt}{\isacharunderscore}{\kern0pt}{\isacharcolon}{\kern0pt}{\isacharcolon}{\kern0pt}oid{\isacharparenright}{\kern0pt}\ {\isacharunderscore}{\kern0pt}\ {\isacharunderscore}{\kern0pt}\ {\isacharunderscore}{\kern0pt}\ {\isasymbottom}\ {\isacharunderscore}{\kern0pt}{\isacharparenright}{\kern0pt}\ \ \ {\isasymRightarrow}\ null\ {\isacharbar}{\kern0pt}\isanewline}%
\SNIP{definition:selectNumericParameter------6}{%
\ \ \ \ \ \ \ \ {\isacharparenleft}{\kern0pt}mk\isactrlsub N\isactrlsub u\isactrlsub m\isactrlsub e\isactrlsub r\isactrlsub i\isactrlsub c\isactrlsub P\isactrlsub a\isactrlsub r\isactrlsub a\isactrlsub m\isactrlsub e\isactrlsub t\isactrlsub e\isactrlsub r\ {\isacharparenleft}{\kern0pt}{\isacharunderscore}{\kern0pt}{\isacharcolon}{\kern0pt}{\isacharcolon}{\kern0pt}oid{\isacharparenright}{\kern0pt}\ {\isacharunderscore}{\kern0pt}\ {\isacharunderscore}{\kern0pt}\ {\isacharunderscore}{\kern0pt}\ {\isasymlfloor}mb{\isacharcolon}{\kern0pt}{\isacharcolon}{\kern0pt}real{\isasymrfloor}\ {\isacharunderscore}{\kern0pt}{\isacharparenright}{\kern0pt}\ {\isasymRightarrow}\isanewline}%
\SNIP{definition:selectNumericParameter------7}{%
\ \ \ \ \ \ \ \ \ \ f\ {\isacharparenleft}{\kern0pt}{\isasymlambda}\ {\isacharparenleft}{\kern0pt}x{\isacharcolon}{\kern0pt}{\isacharcolon}{\kern0pt}{\isacharprime}{\kern0pt}{\isasymalpha}{\isacharparenright}{\kern0pt}\ {\isacharparenleft}{\kern0pt}{\isacharunderscore}{\kern0pt}{\isacharcolon}{\kern0pt}{\isacharcolon}{\kern0pt}{\isacharprime}{\kern0pt}{\isasymbeta}{\isacharparenright}{\kern0pt}{\isachardot}{\kern0pt}\ {\isasymlfloor}{\isasymlfloor}x{\isasymrfloor}{\isasymrfloor}{\isacharparenright}{\kern0pt}\ mb{\isacharparenright}{\kern0pt}{\isachardoublequoteclose}}%
\SNIP{definition:selectNumericParameter-----0}{%
\setisabellecontext{Brake{\isacharunderscore}{\kern0pt}System}%
\isakeywordONE{definition}\isamarkupfalse%
\ select\isactrlsub N\isactrlsub u\isactrlsub m\isactrlsub e\isactrlsub r\isactrlsub i\isactrlsub c\isactrlsub P\isactrlsub a\isactrlsub r\isactrlsub a\isactrlsub m\isactrlsub e\isactrlsub t\isactrlsub e\isactrlsub r{\isasymU}{\isasymN}{\isasymI}{\isasymT}\ {\isacharcolon}{\kern0pt}{\isacharcolon}{\kern0pt}\ {\isachardoublequoteopen}{\isacharparenleft}{\kern0pt}{\isacharparenleft}{\kern0pt}{\isacharprime}{\kern0pt}{\isasymalpha}\ {\isasymRightarrow}\ {\isacharprime}{\kern0pt}{\isasymbeta}\ {\isasymRightarrow}\ {\isasymlangle}{\isasymlangle}{\isacharprime}{\kern0pt}{\isasymalpha}{\isasymrangle}\isactrlsub {\isasymbottom}{\isasymrangle}\isactrlsub {\isasymbottom}{\isacharparenright}{\kern0pt}\ {\isasymRightarrow}\isanewline}%
\SNIP{definition:selectNumericParameter-----1}{%
\ \ \ \ \ \ \ \ \ \ \ \ \ \ \ \ \ \ \ \ \ \ \ \ \ \ \ \ \ \ \ \ \ \ \ \ \ \ \ \ \ \ \ \ string\ {\isasymRightarrow}\ {\isacharprime}{\kern0pt}a{\isacharcolon}{\kern0pt}{\isacharcolon}{\kern0pt}null{\isacharparenright}{\kern0pt}\ {\isasymRightarrow}\isanewline}%
\SNIP{definition:selectNumericParameter-----2}{%
\ \ \ \ \ \ \ \ \ \ \ \ \ \ \ \ \ \ \ \ \ \ \ \ \ \ \ \ \ \ \ \ \ \ \ \ \ \ \ \ \ \ {\isasymT}\isactrlsub N\isactrlsub u\isactrlsub m\isactrlsub e\isactrlsub r\isactrlsub i\isactrlsub c\isactrlsub P\isactrlsub a\isactrlsub r\isactrlsub a\isactrlsub m\isactrlsub e\isactrlsub t\isactrlsub e\isactrlsub r\ {\isasymRightarrow}\ {\isacharprime}{\kern0pt}a{\isachardoublequoteclose}\ \isakeywordTWO{where}\isanewline}%
\SNIP{definition:selectNumericParameter-----3}{%
\ \ {\isachardoublequoteopen}select\isactrlsub N\isactrlsub u\isactrlsub m\isactrlsub e\isactrlsub r\isactrlsub i\isactrlsub c\isactrlsub P\isactrlsub a\isactrlsub r\isactrlsub a\isactrlsub m\isactrlsub e\isactrlsub t\isactrlsub e\isactrlsub r{\isasymU}{\isasymN}{\isasymI}{\isasymT}\ f\ {\isasymequiv}\ {\isacharparenleft}{\kern0pt}{\isasymlambda}\ X{\isacharcolon}{\kern0pt}{\isacharcolon}{\kern0pt}{\isasymT}\isactrlsub N\isactrlsub u\isactrlsub m\isactrlsub e\isactrlsub r\isactrlsub i\isactrlsub c\isactrlsub P\isactrlsub a\isactrlsub r\isactrlsub a\isactrlsub m\isactrlsub e\isactrlsub t\isactrlsub e\isactrlsub r{\isachardot}{\kern0pt}\isanewline}%
\SNIP{definition:selectNumericParameter-----4}{%
\ \ \ \ \ \ case\ X\ of\isanewline}%
\SNIP{definition:selectNumericParameter-----5}{%
\ \ \ \ \ \ \ \ {\isacharparenleft}{\kern0pt}mk\isactrlsub N\isactrlsub u\isactrlsub m\isactrlsub e\isactrlsub r\isactrlsub i\isactrlsub c\isactrlsub P\isactrlsub a\isactrlsub r\isactrlsub a\isactrlsub m\isactrlsub e\isactrlsub t\isactrlsub e\isactrlsub r\ {\isacharparenleft}{\kern0pt}{\isacharunderscore}{\kern0pt}{\isacharcolon}{\kern0pt}{\isacharcolon}{\kern0pt}oid{\isacharparenright}{\kern0pt}\ {\isacharunderscore}{\kern0pt}\ {\isacharunderscore}{\kern0pt}\ {\isacharunderscore}{\kern0pt}\ {\isacharunderscore}{\kern0pt}\ {\isasymbottom}{\isacharparenright}{\kern0pt}\ \ \ {\isasymRightarrow}\ null\ {\isacharbar}{\kern0pt}\isanewline}%
\SNIP{definition:selectNumericParameter-----6}{%
\ \ \ \ \ \ \ \ {\isacharparenleft}{\kern0pt}mk\isactrlsub N\isactrlsub u\isactrlsub m\isactrlsub e\isactrlsub r\isactrlsub i\isactrlsub c\isactrlsub P\isactrlsub a\isactrlsub r\isactrlsub a\isactrlsub m\isactrlsub e\isactrlsub t\isactrlsub e\isactrlsub r\ {\isacharparenleft}{\kern0pt}{\isacharunderscore}{\kern0pt}{\isacharcolon}{\kern0pt}{\isacharcolon}{\kern0pt}oid{\isacharparenright}{\kern0pt}\ {\isacharunderscore}{\kern0pt}\ {\isacharunderscore}{\kern0pt}\ {\isacharunderscore}{\kern0pt}\ {\isacharunderscore}{\kern0pt}\ {\isasymlfloor}mb{\isacharcolon}{\kern0pt}{\isacharcolon}{\kern0pt}string{\isasymrfloor}{\isacharparenright}{\kern0pt}\ {\isasymRightarrow}\isanewline}%
\SNIP{definition:selectNumericParameter-----7}{%
\ \ \ \ \ \ \ \ \ \ f\ {\isacharparenleft}{\kern0pt}{\isasymlambda}\ {\isacharparenleft}{\kern0pt}x{\isacharcolon}{\kern0pt}{\isacharcolon}{\kern0pt}{\isacharprime}{\kern0pt}{\isasymalpha}{\isacharparenright}{\kern0pt}\ {\isacharparenleft}{\kern0pt}{\isacharunderscore}{\kern0pt}{\isacharcolon}{\kern0pt}{\isacharcolon}{\kern0pt}{\isacharprime}{\kern0pt}{\isasymbeta}{\isacharparenright}{\kern0pt}{\isachardot}{\kern0pt}\ {\isasymlfloor}{\isasymlfloor}x{\isasymrfloor}{\isasymrfloor}{\isacharparenright}{\kern0pt}\ mb{\isacharparenright}{\kern0pt}{\isachardoublequoteclose}}%
\SNIP{definition:selectStringParameter---0}{%
\setisabellecontext{Brake{\isacharunderscore}{\kern0pt}System}%
\isakeywordONE{definition}\isamarkupfalse%
\ select\isactrlsub S\isactrlsub t\isactrlsub r\isactrlsub i\isactrlsub n\isactrlsub g\isactrlsub P\isactrlsub a\isactrlsub r\isactrlsub a\isactrlsub m\isactrlsub e\isactrlsub t\isactrlsub e\isactrlsub r{\isasymI}{\isasymD}\ {\isacharcolon}{\kern0pt}{\isacharcolon}{\kern0pt}\ {\isachardoublequoteopen}{\isacharparenleft}{\kern0pt}{\isacharparenleft}{\kern0pt}{\isacharprime}{\kern0pt}{\isasymalpha}\ {\isasymRightarrow}\ {\isacharprime}{\kern0pt}{\isasymbeta}\ {\isasymRightarrow}\ {\isasymlangle}{\isasymlangle}{\isacharprime}{\kern0pt}{\isasymalpha}{\isasymrangle}\isactrlsub {\isasymbottom}{\isasymrangle}\isactrlsub {\isasymbottom}{\isacharparenright}{\kern0pt}\ {\isasymRightarrow}\isanewline}%
\SNIP{definition:selectStringParameter---1}{%
\ \ \ \ \ \ \ \ \ \ \ \ \ \ \ \ \ \ \ \ \ \ \ \ \ \ \ \ \ \ \ \ \ \ \ \ \ \ \ \ \ \ string\ {\isasymRightarrow}\ {\isacharprime}{\kern0pt}a{\isacharcolon}{\kern0pt}{\isacharcolon}{\kern0pt}null{\isacharparenright}{\kern0pt}\ {\isasymRightarrow}\isanewline}%
\SNIP{definition:selectStringParameter---2}{%
\ \ \ \ \ \ \ \ \ \ \ \ \ \ \ \ \ \ \ \ \ \ \ \ \ \ \ \ \ \ \ \ \ \ \ \ \ \ \ \ {\isasymT}\isactrlsub S\isactrlsub t\isactrlsub r\isactrlsub i\isactrlsub n\isactrlsub g\isactrlsub P\isactrlsub a\isactrlsub r\isactrlsub a\isactrlsub m\isactrlsub e\isactrlsub t\isactrlsub e\isactrlsub r\ {\isasymRightarrow}\ {\isacharprime}{\kern0pt}a{\isachardoublequoteclose}\ \isakeywordTWO{where}\isanewline}%
\SNIP{definition:selectStringParameter---3}{%
\ \ {\isachardoublequoteopen}select\isactrlsub S\isactrlsub t\isactrlsub r\isactrlsub i\isactrlsub n\isactrlsub g\isactrlsub P\isactrlsub a\isactrlsub r\isactrlsub a\isactrlsub m\isactrlsub e\isactrlsub t\isactrlsub e\isactrlsub r{\isasymI}{\isasymD}\ f\ {\isasymequiv}\ {\isacharparenleft}{\kern0pt}{\isasymlambda}\ X{\isacharcolon}{\kern0pt}{\isacharcolon}{\kern0pt}{\isasymT}\isactrlsub S\isactrlsub t\isactrlsub r\isactrlsub i\isactrlsub n\isactrlsub g\isactrlsub P\isactrlsub a\isactrlsub r\isactrlsub a\isactrlsub m\isactrlsub e\isactrlsub t\isactrlsub e\isactrlsub r{\isachardot}{\kern0pt}\isanewline}%
\SNIP{definition:selectStringParameter---4}{%
\ \ \ \ \ \ case\ X\ of\isanewline}%
\SNIP{definition:selectStringParameter---5}{%
\ \ \ \ \ \ \ \ {\isacharparenleft}{\kern0pt}mk\isactrlsub S\isactrlsub t\isactrlsub r\isactrlsub i\isactrlsub n\isactrlsub g\isactrlsub P\isactrlsub a\isactrlsub r\isactrlsub a\isactrlsub m\isactrlsub e\isactrlsub t\isactrlsub e\isactrlsub r\ {\isacharparenleft}{\kern0pt}{\isacharunderscore}{\kern0pt}{\isacharcolon}{\kern0pt}{\isacharcolon}{\kern0pt}oid{\isacharparenright}{\kern0pt}\ {\isasymbottom}\ {\isacharunderscore}{\kern0pt}\ {\isacharunderscore}{\kern0pt}\ {\isacharunderscore}{\kern0pt}\ {\isacharunderscore}{\kern0pt}{\isacharparenright}{\kern0pt}\ \ \ {\isasymRightarrow}\ null\ {\isacharbar}{\kern0pt}\isanewline}%
\SNIP{definition:selectStringParameter---6}{%
\ \ \ \ \ \ \ \ {\isacharparenleft}{\kern0pt}mk\isactrlsub S\isactrlsub t\isactrlsub r\isactrlsub i\isactrlsub n\isactrlsub g\isactrlsub P\isactrlsub a\isactrlsub r\isactrlsub a\isactrlsub m\isactrlsub e\isactrlsub t\isactrlsub e\isactrlsub r\ {\isacharparenleft}{\kern0pt}{\isacharunderscore}{\kern0pt}{\isacharcolon}{\kern0pt}{\isacharcolon}{\kern0pt}oid{\isacharparenright}{\kern0pt}\ {\isasymlfloor}mb{\isacharcolon}{\kern0pt}{\isacharcolon}{\kern0pt}string{\isasymrfloor}\ {\isacharunderscore}{\kern0pt}\ {\isacharunderscore}{\kern0pt}\ {\isacharunderscore}{\kern0pt}\ {\isacharunderscore}{\kern0pt}{\isacharparenright}{\kern0pt}\ {\isasymRightarrow}\isanewline}%
\SNIP{definition:selectStringParameter---7}{%
\ \ \ \ \ \ \ \ \ \ f\ {\isacharparenleft}{\kern0pt}{\isasymlambda}\ {\isacharparenleft}{\kern0pt}x{\isacharcolon}{\kern0pt}{\isacharcolon}{\kern0pt}{\isacharprime}{\kern0pt}{\isasymalpha}{\isacharparenright}{\kern0pt}\ {\isacharparenleft}{\kern0pt}{\isacharunderscore}{\kern0pt}{\isacharcolon}{\kern0pt}{\isacharcolon}{\kern0pt}{\isacharprime}{\kern0pt}{\isasymbeta}{\isacharparenright}{\kern0pt}{\isachardot}{\kern0pt}\ {\isasymlfloor}{\isasymlfloor}x{\isasymrfloor}{\isasymrfloor}{\isacharparenright}{\kern0pt}\ mb{\isacharparenright}{\kern0pt}{\isachardoublequoteclose}}%
\SNIP{definition:selectStringParameter-----0}{%
\setisabellecontext{Brake{\isacharunderscore}{\kern0pt}System}%
\isakeywordONE{definition}\isamarkupfalse%
\ select\isactrlsub S\isactrlsub t\isactrlsub r\isactrlsub i\isactrlsub n\isactrlsub g\isactrlsub P\isactrlsub a\isactrlsub r\isactrlsub a\isactrlsub m\isactrlsub e\isactrlsub t\isactrlsub e\isactrlsub r{\isasymN}{\isasymA}{\isasymM}{\isasymE}\ {\isacharcolon}{\kern0pt}{\isacharcolon}{\kern0pt}\ {\isachardoublequoteopen}{\isacharparenleft}{\kern0pt}{\isacharparenleft}{\kern0pt}{\isacharprime}{\kern0pt}{\isasymalpha}\ {\isasymRightarrow}\ {\isacharprime}{\kern0pt}{\isasymbeta}\ {\isasymRightarrow}\ {\isasymlangle}{\isasymlangle}{\isacharprime}{\kern0pt}{\isasymalpha}{\isasymrangle}\isactrlsub {\isasymbottom}{\isasymrangle}\isactrlsub {\isasymbottom}{\isacharparenright}{\kern0pt}\ {\isasymRightarrow}\isanewline}%
\SNIP{definition:selectStringParameter-----1}{%
\ \ \ \ \ \ \ \ \ \ \ \ \ \ \ \ \ \ \ \ \ \ \ \ \ \ \ \ \ \ \ \ \ \ \ \ \ \ \ \ \ \ \ \ \ \ string\ {\isasymRightarrow}\ {\isacharprime}{\kern0pt}a{\isacharcolon}{\kern0pt}{\isacharcolon}{\kern0pt}null{\isacharparenright}{\kern0pt}\ {\isasymRightarrow}\isanewline}%
\SNIP{definition:selectStringParameter-----2}{%
\ \ \ \ \ \ \ \ \ \ \ \ \ \ \ \ \ \ \ \ \ \ \ \ \ \ \ \ \ \ \ \ \ \ \ \ \ \ \ \ \ \ \ \ {\isasymT}\isactrlsub S\isactrlsub t\isactrlsub r\isactrlsub i\isactrlsub n\isactrlsub g\isactrlsub P\isactrlsub a\isactrlsub r\isactrlsub a\isactrlsub m\isactrlsub e\isactrlsub t\isactrlsub e\isactrlsub r\ {\isasymRightarrow}\ {\isacharprime}{\kern0pt}a{\isachardoublequoteclose}\ \isakeywordTWO{where}\isanewline}%
\SNIP{definition:selectStringParameter-----3}{%
\ \ {\isachardoublequoteopen}select\isactrlsub S\isactrlsub t\isactrlsub r\isactrlsub i\isactrlsub n\isactrlsub g\isactrlsub P\isactrlsub a\isactrlsub r\isactrlsub a\isactrlsub m\isactrlsub e\isactrlsub t\isactrlsub e\isactrlsub r{\isasymN}{\isasymA}{\isasymM}{\isasymE}\ f\ {\isasymequiv}\ {\isacharparenleft}{\kern0pt}{\isasymlambda}\ X{\isacharcolon}{\kern0pt}{\isacharcolon}{\kern0pt}{\isasymT}\isactrlsub S\isactrlsub t\isactrlsub r\isactrlsub i\isactrlsub n\isactrlsub g\isactrlsub P\isactrlsub a\isactrlsub r\isactrlsub a\isactrlsub m\isactrlsub e\isactrlsub t\isactrlsub e\isactrlsub r{\isachardot}{\kern0pt}\isanewline}%
\SNIP{definition:selectStringParameter-----4}{%
\ \ \ \ \ \ case\ X\ of\isanewline}%
\SNIP{definition:selectStringParameter-----5}{%
\ \ \ \ \ \ \ \ {\isacharparenleft}{\kern0pt}mk\isactrlsub S\isactrlsub t\isactrlsub r\isactrlsub i\isactrlsub n\isactrlsub g\isactrlsub P\isactrlsub a\isactrlsub r\isactrlsub a\isactrlsub m\isactrlsub e\isactrlsub t\isactrlsub e\isactrlsub r\ {\isacharparenleft}{\kern0pt}{\isacharunderscore}{\kern0pt}{\isacharcolon}{\kern0pt}{\isacharcolon}{\kern0pt}oid{\isacharparenright}{\kern0pt}\ {\isacharunderscore}{\kern0pt}\ {\isasymbottom}\ {\isacharunderscore}{\kern0pt}\ {\isacharunderscore}{\kern0pt}\ {\isacharunderscore}{\kern0pt}{\isacharparenright}{\kern0pt}\ \ \ {\isasymRightarrow}\ null\ {\isacharbar}{\kern0pt}\isanewline}%
\SNIP{definition:selectStringParameter-----6}{%
\ \ \ \ \ \ \ \ {\isacharparenleft}{\kern0pt}mk\isactrlsub S\isactrlsub t\isactrlsub r\isactrlsub i\isactrlsub n\isactrlsub g\isactrlsub P\isactrlsub a\isactrlsub r\isactrlsub a\isactrlsub m\isactrlsub e\isactrlsub t\isactrlsub e\isactrlsub r\ {\isacharparenleft}{\kern0pt}{\isacharunderscore}{\kern0pt}{\isacharcolon}{\kern0pt}{\isacharcolon}{\kern0pt}oid{\isacharparenright}{\kern0pt}\ {\isacharunderscore}{\kern0pt}\ {\isasymlfloor}mb{\isacharcolon}{\kern0pt}{\isacharcolon}{\kern0pt}string{\isasymrfloor}\ {\isacharunderscore}{\kern0pt}\ {\isacharunderscore}{\kern0pt}\ {\isacharunderscore}{\kern0pt}{\isacharparenright}{\kern0pt}\ {\isasymRightarrow}\isanewline}%
\SNIP{definition:selectStringParameter-----7}{%
\ \ \ \ \ \ \ \ \ \ f\ {\isacharparenleft}{\kern0pt}{\isasymlambda}\ {\isacharparenleft}{\kern0pt}x{\isacharcolon}{\kern0pt}{\isacharcolon}{\kern0pt}{\isacharprime}{\kern0pt}{\isasymalpha}{\isacharparenright}{\kern0pt}\ {\isacharparenleft}{\kern0pt}{\isacharunderscore}{\kern0pt}{\isacharcolon}{\kern0pt}{\isacharcolon}{\kern0pt}{\isacharprime}{\kern0pt}{\isasymbeta}{\isacharparenright}{\kern0pt}{\isachardot}{\kern0pt}\ {\isasymlfloor}{\isasymlfloor}x{\isasymrfloor}{\isasymrfloor}{\isacharparenright}{\kern0pt}\ mb{\isacharparenright}{\kern0pt}{\isachardoublequoteclose}}%
\SNIP{definition:selectStringParameter------------0}{%
\setisabellecontext{Brake{\isacharunderscore}{\kern0pt}System}%
\isakeywordONE{definition}\isamarkupfalse%
\ select\isactrlsub S\isactrlsub t\isactrlsub r\isactrlsub i\isactrlsub n\isactrlsub g\isactrlsub P\isactrlsub a\isactrlsub r\isactrlsub a\isactrlsub m\isactrlsub e\isactrlsub t\isactrlsub e\isactrlsub r{\isasymD}{\isasymE}{\isasymS}{\isasymC}{\isasymR}{\isasymI}{\isasymP}{\isasymT}{\isasymI}{\isasymO}{\isasymN}\ {\isacharcolon}{\kern0pt}{\isacharcolon}{\kern0pt}\ {\isachardoublequoteopen}{\isacharparenleft}{\kern0pt}{\isacharparenleft}{\kern0pt}{\isacharprime}{\kern0pt}{\isasymalpha}\ {\isasymRightarrow}\ {\isacharprime}{\kern0pt}{\isasymbeta}\ {\isasymRightarrow}\ {\isasymlangle}{\isasymlangle}{\isacharprime}{\kern0pt}{\isasymalpha}{\isasymrangle}\isactrlsub {\isasymbottom}{\isasymrangle}\isactrlsub {\isasymbottom}{\isacharparenright}{\kern0pt}\ {\isasymRightarrow}\isanewline}%
\SNIP{definition:selectStringParameter------------1}{%
\ \ \ \ \ \ \ \ \ \ \ \ \ \ \ \ \ \ \ \ \ \ \ \ \ \ \ \ \ \ \ \ \ \ \ \ \ \ \ \ \ \ \ \ \ \ \ \ \ \ \ \ string\ {\isasymRightarrow}\ {\isacharprime}{\kern0pt}a{\isacharcolon}{\kern0pt}{\isacharcolon}{\kern0pt}null{\isacharparenright}{\kern0pt}\ {\isasymRightarrow}\isanewline}%
\SNIP{definition:selectStringParameter------------2}{%
\ \ \ \ \ \ \ \ \ \ \ \ \ \ \ \ \ \ \ \ \ \ \ \ \ \ \ \ \ \ \ \ \ \ \ \ \ \ \ \ \ \ \ \ \ \ \ \ \ \ {\isasymT}\isactrlsub S\isactrlsub t\isactrlsub r\isactrlsub i\isactrlsub n\isactrlsub g\isactrlsub P\isactrlsub a\isactrlsub r\isactrlsub a\isactrlsub m\isactrlsub e\isactrlsub t\isactrlsub e\isactrlsub r\ {\isasymRightarrow}\ {\isacharprime}{\kern0pt}a{\isachardoublequoteclose}\ \isakeywordTWO{where}\isanewline}%
\SNIP{definition:selectStringParameter------------3}{%
\ \ {\isachardoublequoteopen}select\isactrlsub S\isactrlsub t\isactrlsub r\isactrlsub i\isactrlsub n\isactrlsub g\isactrlsub P\isactrlsub a\isactrlsub r\isactrlsub a\isactrlsub m\isactrlsub e\isactrlsub t\isactrlsub e\isactrlsub r{\isasymD}{\isasymE}{\isasymS}{\isasymC}{\isasymR}{\isasymI}{\isasymP}{\isasymT}{\isasymI}{\isasymO}{\isasymN}\ f\ {\isasymequiv}\ {\isacharparenleft}{\kern0pt}{\isasymlambda}\ X{\isacharcolon}{\kern0pt}{\isacharcolon}{\kern0pt}{\isasymT}\isactrlsub S\isactrlsub t\isactrlsub r\isactrlsub i\isactrlsub n\isactrlsub g\isactrlsub P\isactrlsub a\isactrlsub r\isactrlsub a\isactrlsub m\isactrlsub e\isactrlsub t\isactrlsub e\isactrlsub r{\isachardot}{\kern0pt}\isanewline}%
\SNIP{definition:selectStringParameter------------4}{%
\ \ \ \ \ \ case\ X\ of\isanewline}%
\SNIP{definition:selectStringParameter------------5}{%
\ \ \ \ \ \ \ \ {\isacharparenleft}{\kern0pt}mk\isactrlsub S\isactrlsub t\isactrlsub r\isactrlsub i\isactrlsub n\isactrlsub g\isactrlsub P\isactrlsub a\isactrlsub r\isactrlsub a\isactrlsub m\isactrlsub e\isactrlsub t\isactrlsub e\isactrlsub r\ {\isacharparenleft}{\kern0pt}{\isacharunderscore}{\kern0pt}{\isacharcolon}{\kern0pt}{\isacharcolon}{\kern0pt}oid{\isacharparenright}{\kern0pt}\ {\isacharunderscore}{\kern0pt}\ {\isacharunderscore}{\kern0pt}\ {\isasymbottom}\ {\isacharunderscore}{\kern0pt}\ {\isacharunderscore}{\kern0pt}{\isacharparenright}{\kern0pt}\ \ \ {\isasymRightarrow}\ null\ {\isacharbar}{\kern0pt}\isanewline}%
\SNIP{definition:selectStringParameter------------6}{%
\ \ \ \ \ \ \ \ {\isacharparenleft}{\kern0pt}mk\isactrlsub S\isactrlsub t\isactrlsub r\isactrlsub i\isactrlsub n\isactrlsub g\isactrlsub P\isactrlsub a\isactrlsub r\isactrlsub a\isactrlsub m\isactrlsub e\isactrlsub t\isactrlsub e\isactrlsub r\ {\isacharparenleft}{\kern0pt}{\isacharunderscore}{\kern0pt}{\isacharcolon}{\kern0pt}{\isacharcolon}{\kern0pt}oid{\isacharparenright}{\kern0pt}\ {\isacharunderscore}{\kern0pt}\ {\isacharunderscore}{\kern0pt}\ {\isasymlfloor}mb{\isacharcolon}{\kern0pt}{\isacharcolon}{\kern0pt}string{\isasymrfloor}\ {\isacharunderscore}{\kern0pt}\ {\isacharunderscore}{\kern0pt}{\isacharparenright}{\kern0pt}\ {\isasymRightarrow}\isanewline}%
\SNIP{definition:selectStringParameter------------7}{%
\ \ \ \ \ \ \ \ \ \ f\ {\isacharparenleft}{\kern0pt}{\isasymlambda}\ {\isacharparenleft}{\kern0pt}x{\isacharcolon}{\kern0pt}{\isacharcolon}{\kern0pt}{\isacharprime}{\kern0pt}{\isasymalpha}{\isacharparenright}{\kern0pt}\ {\isacharparenleft}{\kern0pt}{\isacharunderscore}{\kern0pt}{\isacharcolon}{\kern0pt}{\isacharcolon}{\kern0pt}{\isacharprime}{\kern0pt}{\isasymbeta}{\isacharparenright}{\kern0pt}{\isachardot}{\kern0pt}\ {\isasymlfloor}{\isasymlfloor}x{\isasymrfloor}{\isasymrfloor}{\isacharparenright}{\kern0pt}\ mb{\isacharparenright}{\kern0pt}{\isachardoublequoteclose}}%
\SNIP{definition:selectStringParameter------0}{%
\setisabellecontext{Brake{\isacharunderscore}{\kern0pt}System}%
\isakeywordONE{definition}\isamarkupfalse%
\ select\isactrlsub S\isactrlsub t\isactrlsub r\isactrlsub i\isactrlsub n\isactrlsub g\isactrlsub P\isactrlsub a\isactrlsub r\isactrlsub a\isactrlsub m\isactrlsub e\isactrlsub t\isactrlsub e\isactrlsub r{\isasymV}{\isasymA}{\isasymL}{\isasymU}{\isasymE}\ {\isacharcolon}{\kern0pt}{\isacharcolon}{\kern0pt}\ {\isachardoublequoteopen}{\isacharparenleft}{\kern0pt}{\isacharparenleft}{\kern0pt}{\isacharprime}{\kern0pt}{\isasymalpha}\ {\isasymRightarrow}\ {\isacharprime}{\kern0pt}{\isasymbeta}\ {\isasymRightarrow}\ {\isasymlangle}{\isasymlangle}{\isacharprime}{\kern0pt}{\isasymalpha}{\isasymrangle}\isactrlsub {\isasymbottom}{\isasymrangle}\isactrlsub {\isasymbottom}{\isacharparenright}{\kern0pt}\ {\isasymRightarrow}\isanewline}%
\SNIP{definition:selectStringParameter------1}{%
\ \ \ \ \ \ \ \ \ \ \ \ \ \ \ \ \ \ \ \ \ \ \ \ \ \ \ \ \ \ \ \ \ \ \ \ \ \ \ \ \ \ \ \ string\ {\isasymRightarrow}\ {\isacharprime}{\kern0pt}a{\isacharcolon}{\kern0pt}{\isacharcolon}{\kern0pt}null{\isacharparenright}{\kern0pt}\ {\isasymRightarrow}\isanewline}%
\SNIP{definition:selectStringParameter------2}{%
\ \ \ \ \ \ \ \ \ \ \ \ \ \ \ \ \ \ \ \ \ \ \ \ \ \ \ \ \ \ \ \ \ \ \ \ \ \ \ \ \ \ {\isasymT}\isactrlsub S\isactrlsub t\isactrlsub r\isactrlsub i\isactrlsub n\isactrlsub g\isactrlsub P\isactrlsub a\isactrlsub r\isactrlsub a\isactrlsub m\isactrlsub e\isactrlsub t\isactrlsub e\isactrlsub r\ {\isasymRightarrow}\ {\isacharprime}{\kern0pt}a{\isachardoublequoteclose}\ \isakeywordTWO{where}\isanewline}%
\SNIP{definition:selectStringParameter------3}{%
\ \ {\isachardoublequoteopen}select\isactrlsub S\isactrlsub t\isactrlsub r\isactrlsub i\isactrlsub n\isactrlsub g\isactrlsub P\isactrlsub a\isactrlsub r\isactrlsub a\isactrlsub m\isactrlsub e\isactrlsub t\isactrlsub e\isactrlsub r{\isasymV}{\isasymA}{\isasymL}{\isasymU}{\isasymE}\ f\ {\isasymequiv}\ {\isacharparenleft}{\kern0pt}{\isasymlambda}\ X{\isacharcolon}{\kern0pt}{\isacharcolon}{\kern0pt}{\isasymT}\isactrlsub S\isactrlsub t\isactrlsub r\isactrlsub i\isactrlsub n\isactrlsub g\isactrlsub P\isactrlsub a\isactrlsub r\isactrlsub a\isactrlsub m\isactrlsub e\isactrlsub t\isactrlsub e\isactrlsub r{\isachardot}{\kern0pt}\isanewline}%
\SNIP{definition:selectStringParameter------4}{%
\ \ \ \ \ \ case\ X\ of\isanewline}%
\SNIP{definition:selectStringParameter------5}{%
\ \ \ \ \ \ \ \ {\isacharparenleft}{\kern0pt}mk\isactrlsub S\isactrlsub t\isactrlsub r\isactrlsub i\isactrlsub n\isactrlsub g\isactrlsub P\isactrlsub a\isactrlsub r\isactrlsub a\isactrlsub m\isactrlsub e\isactrlsub t\isactrlsub e\isactrlsub r\ {\isacharparenleft}{\kern0pt}{\isacharunderscore}{\kern0pt}{\isacharcolon}{\kern0pt}{\isacharcolon}{\kern0pt}oid{\isacharparenright}{\kern0pt}\ {\isacharunderscore}{\kern0pt}\ {\isacharunderscore}{\kern0pt}\ {\isacharunderscore}{\kern0pt}\ {\isasymbottom}\ {\isacharunderscore}{\kern0pt}{\isacharparenright}{\kern0pt}\ \ \ {\isasymRightarrow}\ null\ {\isacharbar}{\kern0pt}\isanewline}%
\SNIP{definition:selectStringParameter------6}{%
\ \ \ \ \ \ \ \ {\isacharparenleft}{\kern0pt}mk\isactrlsub S\isactrlsub t\isactrlsub r\isactrlsub i\isactrlsub n\isactrlsub g\isactrlsub P\isactrlsub a\isactrlsub r\isactrlsub a\isactrlsub m\isactrlsub e\isactrlsub t\isactrlsub e\isactrlsub r\ {\isacharparenleft}{\kern0pt}{\isacharunderscore}{\kern0pt}{\isacharcolon}{\kern0pt}{\isacharcolon}{\kern0pt}oid{\isacharparenright}{\kern0pt}\ {\isacharunderscore}{\kern0pt}\ {\isacharunderscore}{\kern0pt}\ {\isacharunderscore}{\kern0pt}\ {\isasymlfloor}mb{\isacharcolon}{\kern0pt}{\isacharcolon}{\kern0pt}string{\isasymrfloor}\ {\isacharunderscore}{\kern0pt}{\isacharparenright}{\kern0pt}\ {\isasymRightarrow}\isanewline}%
\SNIP{definition:selectStringParameter------7}{%
\ \ \ \ \ \ \ \ \ \ f\ {\isacharparenleft}{\kern0pt}{\isasymlambda}\ {\isacharparenleft}{\kern0pt}x{\isacharcolon}{\kern0pt}{\isacharcolon}{\kern0pt}{\isacharprime}{\kern0pt}{\isasymalpha}{\isacharparenright}{\kern0pt}\ {\isacharparenleft}{\kern0pt}{\isacharunderscore}{\kern0pt}{\isacharcolon}{\kern0pt}{\isacharcolon}{\kern0pt}{\isacharprime}{\kern0pt}{\isasymbeta}{\isacharparenright}{\kern0pt}{\isachardot}{\kern0pt}\ {\isasymlfloor}{\isasymlfloor}x{\isasymrfloor}{\isasymrfloor}{\isacharparenright}{\kern0pt}\ mb{\isacharparenright}{\kern0pt}{\isachardoublequoteclose}}%
\SNIP{definition:selectStringParameter-----0}{%
\setisabellecontext{Brake{\isacharunderscore}{\kern0pt}System}%
\isakeywordONE{definition}\isamarkupfalse%
\ select\isactrlsub S\isactrlsub t\isactrlsub r\isactrlsub i\isactrlsub n\isactrlsub g\isactrlsub P\isactrlsub a\isactrlsub r\isactrlsub a\isactrlsub m\isactrlsub e\isactrlsub t\isactrlsub e\isactrlsub r{\isasymU}{\isasymN}{\isasymI}{\isasymT}\ {\isacharcolon}{\kern0pt}{\isacharcolon}{\kern0pt}\ {\isachardoublequoteopen}{\isacharparenleft}{\kern0pt}{\isacharparenleft}{\kern0pt}{\isacharprime}{\kern0pt}{\isasymalpha}\ {\isasymRightarrow}\ {\isacharprime}{\kern0pt}{\isasymbeta}\ {\isasymRightarrow}\ {\isasymlangle}{\isasymlangle}{\isacharprime}{\kern0pt}{\isasymalpha}{\isasymrangle}\isactrlsub {\isasymbottom}{\isasymrangle}\isactrlsub {\isasymbottom}{\isacharparenright}{\kern0pt}\ {\isasymRightarrow}\isanewline}%
\SNIP{definition:selectStringParameter-----1}{%
\ \ \ \ \ \ \ \ \ \ \ \ \ \ \ \ \ \ \ \ \ \ \ \ \ \ \ \ \ \ \ \ \ \ \ \ \ \ \ \ \ \ \ \ string\ {\isasymRightarrow}\ {\isacharprime}{\kern0pt}a{\isacharcolon}{\kern0pt}{\isacharcolon}{\kern0pt}null{\isacharparenright}{\kern0pt}\ {\isasymRightarrow}\isanewline}%
\SNIP{definition:selectStringParameter-----2}{%
\ \ \ \ \ \ \ \ \ \ \ \ \ \ \ \ \ \ \ \ \ \ \ \ \ \ \ \ \ \ \ \ \ \ \ \ \ \ \ \ \ \ {\isasymT}\isactrlsub S\isactrlsub t\isactrlsub r\isactrlsub i\isactrlsub n\isactrlsub g\isactrlsub P\isactrlsub a\isactrlsub r\isactrlsub a\isactrlsub m\isactrlsub e\isactrlsub t\isactrlsub e\isactrlsub r\ {\isasymRightarrow}\ {\isacharprime}{\kern0pt}a{\isachardoublequoteclose}\ \isakeywordTWO{where}\isanewline}%
\SNIP{definition:selectStringParameter-----3}{%
\ \ {\isachardoublequoteopen}select\isactrlsub S\isactrlsub t\isactrlsub r\isactrlsub i\isactrlsub n\isactrlsub g\isactrlsub P\isactrlsub a\isactrlsub r\isactrlsub a\isactrlsub m\isactrlsub e\isactrlsub t\isactrlsub e\isactrlsub r{\isasymU}{\isasymN}{\isasymI}{\isasymT}\ f\ {\isasymequiv}\ {\isacharparenleft}{\kern0pt}{\isasymlambda}\ X{\isacharcolon}{\kern0pt}{\isacharcolon}{\kern0pt}{\isasymT}\isactrlsub S\isactrlsub t\isactrlsub r\isactrlsub i\isactrlsub n\isactrlsub g\isactrlsub P\isactrlsub a\isactrlsub r\isactrlsub a\isactrlsub m\isactrlsub e\isactrlsub t\isactrlsub e\isactrlsub r{\isachardot}{\kern0pt}\isanewline}%
\SNIP{definition:selectStringParameter-----4}{%
\ \ \ \ \ \ case\ X\ of\isanewline}%
\SNIP{definition:selectStringParameter-----5}{%
\ \ \ \ \ \ \ \ {\isacharparenleft}{\kern0pt}mk\isactrlsub S\isactrlsub t\isactrlsub r\isactrlsub i\isactrlsub n\isactrlsub g\isactrlsub P\isactrlsub a\isactrlsub r\isactrlsub a\isactrlsub m\isactrlsub e\isactrlsub t\isactrlsub e\isactrlsub r\ {\isacharparenleft}{\kern0pt}{\isacharunderscore}{\kern0pt}{\isacharcolon}{\kern0pt}{\isacharcolon}{\kern0pt}oid{\isacharparenright}{\kern0pt}\ {\isacharunderscore}{\kern0pt}\ {\isacharunderscore}{\kern0pt}\ {\isacharunderscore}{\kern0pt}\ {\isacharunderscore}{\kern0pt}\ {\isasymbottom}{\isacharparenright}{\kern0pt}\ \ \ {\isasymRightarrow}\ null\ {\isacharbar}{\kern0pt}\isanewline}%
\SNIP{definition:selectStringParameter-----6}{%
\ \ \ \ \ \ \ \ {\isacharparenleft}{\kern0pt}mk\isactrlsub S\isactrlsub t\isactrlsub r\isactrlsub i\isactrlsub n\isactrlsub g\isactrlsub P\isactrlsub a\isactrlsub r\isactrlsub a\isactrlsub m\isactrlsub e\isactrlsub t\isactrlsub e\isactrlsub r\ {\isacharparenleft}{\kern0pt}{\isacharunderscore}{\kern0pt}{\isacharcolon}{\kern0pt}{\isacharcolon}{\kern0pt}oid{\isacharparenright}{\kern0pt}\ {\isacharunderscore}{\kern0pt}\ {\isacharunderscore}{\kern0pt}\ {\isacharunderscore}{\kern0pt}\ {\isacharunderscore}{\kern0pt}\ {\isasymlfloor}mb{\isacharcolon}{\kern0pt}{\isacharcolon}{\kern0pt}string{\isasymrfloor}{\isacharparenright}{\kern0pt}\ {\isasymRightarrow}\isanewline}%
\SNIP{definition:selectStringParameter-----7}{%
\ \ \ \ \ \ \ \ \ \ f\ {\isacharparenleft}{\kern0pt}{\isasymlambda}\ {\isacharparenleft}{\kern0pt}x{\isacharcolon}{\kern0pt}{\isacharcolon}{\kern0pt}{\isacharprime}{\kern0pt}{\isasymalpha}{\isacharparenright}{\kern0pt}\ {\isacharparenleft}{\kern0pt}{\isacharunderscore}{\kern0pt}{\isacharcolon}{\kern0pt}{\isacharcolon}{\kern0pt}{\isacharprime}{\kern0pt}{\isasymbeta}{\isacharparenright}{\kern0pt}{\isachardot}{\kern0pt}\ {\isasymlfloor}{\isasymlfloor}x{\isasymrfloor}{\isasymrfloor}{\isacharparenright}{\kern0pt}\ mb{\isacharparenright}{\kern0pt}{\isachardoublequoteclose}}%
\SNIP{definition:selectBooleanParameter---0}{%
\setisabellecontext{Brake{\isacharunderscore}{\kern0pt}System}%
\isakeywordONE{definition}\isamarkupfalse%
\ select\isactrlsub B\isactrlsub o\isactrlsub o\isactrlsub l\isactrlsub e\isactrlsub a\isactrlsub n\isactrlsub P\isactrlsub a\isactrlsub r\isactrlsub a\isactrlsub m\isactrlsub e\isactrlsub t\isactrlsub e\isactrlsub r{\isasymI}{\isasymD}\ {\isacharcolon}{\kern0pt}{\isacharcolon}{\kern0pt}\ {\isachardoublequoteopen}{\isacharparenleft}{\kern0pt}{\isacharparenleft}{\kern0pt}{\isacharprime}{\kern0pt}{\isasymalpha}\ {\isasymRightarrow}\ {\isacharprime}{\kern0pt}{\isasymbeta}\ {\isasymRightarrow}\ {\isasymlangle}{\isasymlangle}{\isacharprime}{\kern0pt}{\isasymalpha}{\isasymrangle}\isactrlsub {\isasymbottom}{\isasymrangle}\isactrlsub {\isasymbottom}{\isacharparenright}{\kern0pt}\ {\isasymRightarrow}\isanewline}%
\SNIP{definition:selectBooleanParameter---1}{%
\ \ \ \ \ \ \ \ \ \ \ \ \ \ \ \ \ \ \ \ \ \ \ \ \ \ \ \ \ \ \ \ \ \ \ \ \ \ \ \ \ \ string\ {\isasymRightarrow}\ {\isacharprime}{\kern0pt}a{\isacharcolon}{\kern0pt}{\isacharcolon}{\kern0pt}null{\isacharparenright}{\kern0pt}\ {\isasymRightarrow}\isanewline}%
\SNIP{definition:selectBooleanParameter---2}{%
\ \ \ \ \ \ \ \ \ \ \ \ \ \ \ \ \ \ \ \ \ \ \ \ \ \ \ \ \ \ \ \ \ \ \ \ \ \ \ \ {\isasymT}\isactrlsub B\isactrlsub o\isactrlsub o\isactrlsub l\isactrlsub e\isactrlsub a\isactrlsub n\isactrlsub P\isactrlsub a\isactrlsub r\isactrlsub a\isactrlsub m\isactrlsub e\isactrlsub t\isactrlsub e\isactrlsub r\ {\isasymRightarrow}\ {\isacharprime}{\kern0pt}a{\isachardoublequoteclose}\ \isakeywordTWO{where}\isanewline}%
\SNIP{definition:selectBooleanParameter---3}{%
\ \ {\isachardoublequoteopen}select\isactrlsub B\isactrlsub o\isactrlsub o\isactrlsub l\isactrlsub e\isactrlsub a\isactrlsub n\isactrlsub P\isactrlsub a\isactrlsub r\isactrlsub a\isactrlsub m\isactrlsub e\isactrlsub t\isactrlsub e\isactrlsub r{\isasymI}{\isasymD}\ f\ {\isasymequiv}\ {\isacharparenleft}{\kern0pt}{\isasymlambda}\ X{\isacharcolon}{\kern0pt}{\isacharcolon}{\kern0pt}{\isasymT}\isactrlsub B\isactrlsub o\isactrlsub o\isactrlsub l\isactrlsub e\isactrlsub a\isactrlsub n\isactrlsub P\isactrlsub a\isactrlsub r\isactrlsub a\isactrlsub m\isactrlsub e\isactrlsub t\isactrlsub e\isactrlsub r{\isachardot}{\kern0pt}\isanewline}%
\SNIP{definition:selectBooleanParameter---4}{%
\ \ \ \ \ \ case\ X\ of\isanewline}%
\SNIP{definition:selectBooleanParameter---5}{%
\ \ \ \ \ \ \ \ {\isacharparenleft}{\kern0pt}mk\isactrlsub B\isactrlsub o\isactrlsub o\isactrlsub l\isactrlsub e\isactrlsub a\isactrlsub n\isactrlsub P\isactrlsub a\isactrlsub r\isactrlsub a\isactrlsub m\isactrlsub e\isactrlsub t\isactrlsub e\isactrlsub r\ {\isacharparenleft}{\kern0pt}{\isacharunderscore}{\kern0pt}{\isacharcolon}{\kern0pt}{\isacharcolon}{\kern0pt}oid{\isacharparenright}{\kern0pt}\ {\isasymbottom}\ {\isacharunderscore}{\kern0pt}\ {\isacharunderscore}{\kern0pt}\ {\isacharunderscore}{\kern0pt}{\isacharparenright}{\kern0pt}\ \ \ {\isasymRightarrow}\ null\ {\isacharbar}{\kern0pt}\isanewline}%
\SNIP{definition:selectBooleanParameter---6}{%
\ \ \ \ \ \ \ \ {\isacharparenleft}{\kern0pt}mk\isactrlsub B\isactrlsub o\isactrlsub o\isactrlsub l\isactrlsub e\isactrlsub a\isactrlsub n\isactrlsub P\isactrlsub a\isactrlsub r\isactrlsub a\isactrlsub m\isactrlsub e\isactrlsub t\isactrlsub e\isactrlsub r\ {\isacharparenleft}{\kern0pt}{\isacharunderscore}{\kern0pt}{\isacharcolon}{\kern0pt}{\isacharcolon}{\kern0pt}oid{\isacharparenright}{\kern0pt}\ {\isasymlfloor}mb{\isacharcolon}{\kern0pt}{\isacharcolon}{\kern0pt}string{\isasymrfloor}\ {\isacharunderscore}{\kern0pt}\ {\isacharunderscore}{\kern0pt}\ {\isacharunderscore}{\kern0pt}{\isacharparenright}{\kern0pt}\ {\isasymRightarrow}\isanewline}%
\SNIP{definition:selectBooleanParameter---7}{%
\ \ \ \ \ \ \ \ \ \ f\ {\isacharparenleft}{\kern0pt}{\isasymlambda}\ {\isacharparenleft}{\kern0pt}x{\isacharcolon}{\kern0pt}{\isacharcolon}{\kern0pt}{\isacharprime}{\kern0pt}{\isasymalpha}{\isacharparenright}{\kern0pt}\ {\isacharparenleft}{\kern0pt}{\isacharunderscore}{\kern0pt}{\isacharcolon}{\kern0pt}{\isacharcolon}{\kern0pt}{\isacharprime}{\kern0pt}{\isasymbeta}{\isacharparenright}{\kern0pt}{\isachardot}{\kern0pt}\ {\isasymlfloor}{\isasymlfloor}x{\isasymrfloor}{\isasymrfloor}{\isacharparenright}{\kern0pt}\ mb{\isacharparenright}{\kern0pt}{\isachardoublequoteclose}}%
\SNIP{definition:selectBooleanParameter-----0}{%
\setisabellecontext{Brake{\isacharunderscore}{\kern0pt}System}%
\isakeywordONE{definition}\isamarkupfalse%
\ select\isactrlsub B\isactrlsub o\isactrlsub o\isactrlsub l\isactrlsub e\isactrlsub a\isactrlsub n\isactrlsub P\isactrlsub a\isactrlsub r\isactrlsub a\isactrlsub m\isactrlsub e\isactrlsub t\isactrlsub e\isactrlsub r{\isasymN}{\isasymA}{\isasymM}{\isasymE}\ {\isacharcolon}{\kern0pt}{\isacharcolon}{\kern0pt}\ {\isachardoublequoteopen}{\isacharparenleft}{\kern0pt}{\isacharparenleft}{\kern0pt}{\isacharprime}{\kern0pt}{\isasymalpha}\ {\isasymRightarrow}\ {\isacharprime}{\kern0pt}{\isasymbeta}\ {\isasymRightarrow}\ {\isasymlangle}{\isasymlangle}{\isacharprime}{\kern0pt}{\isasymalpha}{\isasymrangle}\isactrlsub {\isasymbottom}{\isasymrangle}\isactrlsub {\isasymbottom}{\isacharparenright}{\kern0pt}\ {\isasymRightarrow}\isanewline}%
\SNIP{definition:selectBooleanParameter-----1}{%
\ \ \ \ \ \ \ \ \ \ \ \ \ \ \ \ \ \ \ \ \ \ \ \ \ \ \ \ \ \ \ \ \ \ \ \ \ \ \ \ \ \ \ \ \ \ string\ {\isasymRightarrow}\ {\isacharprime}{\kern0pt}a{\isacharcolon}{\kern0pt}{\isacharcolon}{\kern0pt}null{\isacharparenright}{\kern0pt}\ {\isasymRightarrow}\isanewline}%
\SNIP{definition:selectBooleanParameter-----2}{%
\ \ \ \ \ \ \ \ \ \ \ \ \ \ \ \ \ \ \ \ \ \ \ \ \ \ \ \ \ \ \ \ \ \ \ \ \ \ \ \ \ \ \ \ {\isasymT}\isactrlsub B\isactrlsub o\isactrlsub o\isactrlsub l\isactrlsub e\isactrlsub a\isactrlsub n\isactrlsub P\isactrlsub a\isactrlsub r\isactrlsub a\isactrlsub m\isactrlsub e\isactrlsub t\isactrlsub e\isactrlsub r\ {\isasymRightarrow}\ {\isacharprime}{\kern0pt}a{\isachardoublequoteclose}\ \isakeywordTWO{where}\isanewline}%
\SNIP{definition:selectBooleanParameter-----3}{%
\ \ {\isachardoublequoteopen}select\isactrlsub B\isactrlsub o\isactrlsub o\isactrlsub l\isactrlsub e\isactrlsub a\isactrlsub n\isactrlsub P\isactrlsub a\isactrlsub r\isactrlsub a\isactrlsub m\isactrlsub e\isactrlsub t\isactrlsub e\isactrlsub r{\isasymN}{\isasymA}{\isasymM}{\isasymE}\ f\ {\isasymequiv}\ {\isacharparenleft}{\kern0pt}{\isasymlambda}\ X{\isacharcolon}{\kern0pt}{\isacharcolon}{\kern0pt}{\isasymT}\isactrlsub B\isactrlsub o\isactrlsub o\isactrlsub l\isactrlsub e\isactrlsub a\isactrlsub n\isactrlsub P\isactrlsub a\isactrlsub r\isactrlsub a\isactrlsub m\isactrlsub e\isactrlsub t\isactrlsub e\isactrlsub r{\isachardot}{\kern0pt}\isanewline}%
\SNIP{definition:selectBooleanParameter-----4}{%
\ \ \ \ \ \ case\ X\ of\isanewline}%
\SNIP{definition:selectBooleanParameter-----5}{%
\ \ \ \ \ \ \ \ {\isacharparenleft}{\kern0pt}mk\isactrlsub B\isactrlsub o\isactrlsub o\isactrlsub l\isactrlsub e\isactrlsub a\isactrlsub n\isactrlsub P\isactrlsub a\isactrlsub r\isactrlsub a\isactrlsub m\isactrlsub e\isactrlsub t\isactrlsub e\isactrlsub r\ {\isacharparenleft}{\kern0pt}{\isacharunderscore}{\kern0pt}{\isacharcolon}{\kern0pt}{\isacharcolon}{\kern0pt}oid{\isacharparenright}{\kern0pt}\ {\isacharunderscore}{\kern0pt}\ {\isasymbottom}\ {\isacharunderscore}{\kern0pt}\ {\isacharunderscore}{\kern0pt}{\isacharparenright}{\kern0pt}\ \ \ {\isasymRightarrow}\ null\ {\isacharbar}{\kern0pt}\isanewline}%
\SNIP{definition:selectBooleanParameter-----6}{%
\ \ \ \ \ \ \ \ {\isacharparenleft}{\kern0pt}mk\isactrlsub B\isactrlsub o\isactrlsub o\isactrlsub l\isactrlsub e\isactrlsub a\isactrlsub n\isactrlsub P\isactrlsub a\isactrlsub r\isactrlsub a\isactrlsub m\isactrlsub e\isactrlsub t\isactrlsub e\isactrlsub r\ {\isacharparenleft}{\kern0pt}{\isacharunderscore}{\kern0pt}{\isacharcolon}{\kern0pt}{\isacharcolon}{\kern0pt}oid{\isacharparenright}{\kern0pt}\ {\isacharunderscore}{\kern0pt}\ {\isasymlfloor}mb{\isacharcolon}{\kern0pt}{\isacharcolon}{\kern0pt}string{\isasymrfloor}\ {\isacharunderscore}{\kern0pt}\ {\isacharunderscore}{\kern0pt}{\isacharparenright}{\kern0pt}\ {\isasymRightarrow}\isanewline}%
\SNIP{definition:selectBooleanParameter-----7}{%
\ \ \ \ \ \ \ \ \ \ f\ {\isacharparenleft}{\kern0pt}{\isasymlambda}\ {\isacharparenleft}{\kern0pt}x{\isacharcolon}{\kern0pt}{\isacharcolon}{\kern0pt}{\isacharprime}{\kern0pt}{\isasymalpha}{\isacharparenright}{\kern0pt}\ {\isacharparenleft}{\kern0pt}{\isacharunderscore}{\kern0pt}{\isacharcolon}{\kern0pt}{\isacharcolon}{\kern0pt}{\isacharprime}{\kern0pt}{\isasymbeta}{\isacharparenright}{\kern0pt}{\isachardot}{\kern0pt}\ {\isasymlfloor}{\isasymlfloor}x{\isasymrfloor}{\isasymrfloor}{\isacharparenright}{\kern0pt}\ mb{\isacharparenright}{\kern0pt}{\isachardoublequoteclose}}%
\SNIP{definition:selectBooleanParameter------------0}{%
\setisabellecontext{Brake{\isacharunderscore}{\kern0pt}System}%
\isakeywordONE{definition}\isamarkupfalse%
\ select\isactrlsub B\isactrlsub o\isactrlsub o\isactrlsub l\isactrlsub e\isactrlsub a\isactrlsub n\isactrlsub P\isactrlsub a\isactrlsub r\isactrlsub a\isactrlsub m\isactrlsub e\isactrlsub t\isactrlsub e\isactrlsub r{\isasymD}{\isasymE}{\isasymS}{\isasymC}{\isasymR}{\isasymI}{\isasymP}{\isasymT}{\isasymI}{\isasymO}{\isasymN}\ {\isacharcolon}{\kern0pt}{\isacharcolon}{\kern0pt}\ {\isachardoublequoteopen}{\isacharparenleft}{\kern0pt}{\isacharparenleft}{\kern0pt}{\isacharprime}{\kern0pt}{\isasymalpha}\ {\isasymRightarrow}\ {\isacharprime}{\kern0pt}{\isasymbeta}\ {\isasymRightarrow}\ {\isasymlangle}{\isasymlangle}{\isacharprime}{\kern0pt}{\isasymalpha}{\isasymrangle}\isactrlsub {\isasymbottom}{\isasymrangle}\isactrlsub {\isasymbottom}{\isacharparenright}{\kern0pt}\ {\isasymRightarrow}\isanewline}%
\SNIP{definition:selectBooleanParameter------------1}{%
\ \ \ \ \ \ \ \ \ \ \ \ \ \ \ \ \ \ \ \ \ \ \ \ \ \ \ \ \ \ \ \ \ \ \ \ \ \ \ \ \ \ \ \ \ \ \ \ \ \ \ \ \ \ string\ {\isasymRightarrow}\ {\isacharprime}{\kern0pt}a{\isacharcolon}{\kern0pt}{\isacharcolon}{\kern0pt}null{\isacharparenright}{\kern0pt}\ {\isasymRightarrow}\isanewline}%
\SNIP{definition:selectBooleanParameter------------2}{%
\ \ \ \ \ \ \ \ \ \ \ \ \ \ \ \ \ \ \ \ \ \ \ \ \ \ \ \ \ \ \ \ \ \ \ \ \ \ \ \ \ \ \ \ \ \ \ \ \ \ \ \ {\isasymT}\isactrlsub B\isactrlsub o\isactrlsub o\isactrlsub l\isactrlsub e\isactrlsub a\isactrlsub n\isactrlsub P\isactrlsub a\isactrlsub r\isactrlsub a\isactrlsub m\isactrlsub e\isactrlsub t\isactrlsub e\isactrlsub r\ {\isasymRightarrow}\ {\isacharprime}{\kern0pt}a{\isachardoublequoteclose}\ \isakeywordTWO{where}\isanewline}%
\SNIP{definition:selectBooleanParameter------------3}{%
\ \ {\isachardoublequoteopen}select\isactrlsub B\isactrlsub o\isactrlsub o\isactrlsub l\isactrlsub e\isactrlsub a\isactrlsub n\isactrlsub P\isactrlsub a\isactrlsub r\isactrlsub a\isactrlsub m\isactrlsub e\isactrlsub t\isactrlsub e\isactrlsub r{\isasymD}{\isasymE}{\isasymS}{\isasymC}{\isasymR}{\isasymI}{\isasymP}{\isasymT}{\isasymI}{\isasymO}{\isasymN}\ f\ {\isasymequiv}\ {\isacharparenleft}{\kern0pt}{\isasymlambda}\ X{\isacharcolon}{\kern0pt}{\isacharcolon}{\kern0pt}{\isasymT}\isactrlsub B\isactrlsub o\isactrlsub o\isactrlsub l\isactrlsub e\isactrlsub a\isactrlsub n\isactrlsub P\isactrlsub a\isactrlsub r\isactrlsub a\isactrlsub m\isactrlsub e\isactrlsub t\isactrlsub e\isactrlsub r{\isachardot}{\kern0pt}\isanewline}%
\SNIP{definition:selectBooleanParameter------------4}{%
\ \ \ \ \ \ case\ X\ of\isanewline}%
\SNIP{definition:selectBooleanParameter------------5}{%
\ \ \ \ \ \ \ \ {\isacharparenleft}{\kern0pt}mk\isactrlsub B\isactrlsub o\isactrlsub o\isactrlsub l\isactrlsub e\isactrlsub a\isactrlsub n\isactrlsub P\isactrlsub a\isactrlsub r\isactrlsub a\isactrlsub m\isactrlsub e\isactrlsub t\isactrlsub e\isactrlsub r\ {\isacharparenleft}{\kern0pt}{\isacharunderscore}{\kern0pt}{\isacharcolon}{\kern0pt}{\isacharcolon}{\kern0pt}oid{\isacharparenright}{\kern0pt}\ {\isacharunderscore}{\kern0pt}\ {\isacharunderscore}{\kern0pt}\ {\isasymbottom}\ {\isacharunderscore}{\kern0pt}{\isacharparenright}{\kern0pt}\ \ \ {\isasymRightarrow}\ null\ {\isacharbar}{\kern0pt}\isanewline}%
\SNIP{definition:selectBooleanParameter------------6}{%
\ \ \ \ \ \ \ \ {\isacharparenleft}{\kern0pt}mk\isactrlsub B\isactrlsub o\isactrlsub o\isactrlsub l\isactrlsub e\isactrlsub a\isactrlsub n\isactrlsub P\isactrlsub a\isactrlsub r\isactrlsub a\isactrlsub m\isactrlsub e\isactrlsub t\isactrlsub e\isactrlsub r\ {\isacharparenleft}{\kern0pt}{\isacharunderscore}{\kern0pt}{\isacharcolon}{\kern0pt}{\isacharcolon}{\kern0pt}oid{\isacharparenright}{\kern0pt}\ {\isacharunderscore}{\kern0pt}\ {\isacharunderscore}{\kern0pt}\ {\isasymlfloor}mb{\isacharcolon}{\kern0pt}{\isacharcolon}{\kern0pt}string{\isasymrfloor}\ {\isacharunderscore}{\kern0pt}{\isacharparenright}{\kern0pt}\ {\isasymRightarrow}\isanewline}%
\SNIP{definition:selectBooleanParameter------------7}{%
\ \ \ \ \ \ \ \ \ \ f\ {\isacharparenleft}{\kern0pt}{\isasymlambda}\ {\isacharparenleft}{\kern0pt}x{\isacharcolon}{\kern0pt}{\isacharcolon}{\kern0pt}{\isacharprime}{\kern0pt}{\isasymalpha}{\isacharparenright}{\kern0pt}\ {\isacharparenleft}{\kern0pt}{\isacharunderscore}{\kern0pt}{\isacharcolon}{\kern0pt}{\isacharcolon}{\kern0pt}{\isacharprime}{\kern0pt}{\isasymbeta}{\isacharparenright}{\kern0pt}{\isachardot}{\kern0pt}\ {\isasymlfloor}{\isasymlfloor}x{\isasymrfloor}{\isasymrfloor}{\isacharparenright}{\kern0pt}\ mb{\isacharparenright}{\kern0pt}{\isachardoublequoteclose}}%
\SNIP{definition:selectBooleanParameter------0}{%
\setisabellecontext{Brake{\isacharunderscore}{\kern0pt}System}%
\isakeywordONE{definition}\isamarkupfalse%
\ select\isactrlsub B\isactrlsub o\isactrlsub o\isactrlsub l\isactrlsub e\isactrlsub a\isactrlsub n\isactrlsub P\isactrlsub a\isactrlsub r\isactrlsub a\isactrlsub m\isactrlsub e\isactrlsub t\isactrlsub e\isactrlsub r{\isasymV}{\isasymA}{\isasymL}{\isasymU}{\isasymE}\ {\isacharcolon}{\kern0pt}{\isacharcolon}{\kern0pt}\ {\isachardoublequoteopen}{\isacharparenleft}{\kern0pt}{\isacharparenleft}{\kern0pt}{\isacharprime}{\kern0pt}{\isasymalpha}\ {\isasymRightarrow}\ {\isacharprime}{\kern0pt}{\isasymbeta}\ {\isasymRightarrow}\ {\isasymlangle}{\isasymlangle}{\isacharprime}{\kern0pt}{\isasymalpha}{\isasymrangle}\isactrlsub {\isasymbottom}{\isasymrangle}\isactrlsub {\isasymbottom}{\isacharparenright}{\kern0pt}\ {\isasymRightarrow}\isanewline}%
\SNIP{definition:selectBooleanParameter------1}{%
\ \ \ \ \ \ \ \ \ \ \ \ \ \ \ \ \ \ \ \ \ \ \ \ \ \ \ \ \ \ \ \ \ \ \ \ \ \ \ \ \ \ \ \ \ \ bool\ {\isasymRightarrow}\ {\isacharprime}{\kern0pt}a{\isacharcolon}{\kern0pt}{\isacharcolon}{\kern0pt}null{\isacharparenright}{\kern0pt}\ {\isasymRightarrow}\isanewline}%
\SNIP{definition:selectBooleanParameter------2}{%
\ \ \ \ \ \ \ \ \ \ \ \ \ \ \ \ \ \ \ \ \ \ \ \ \ \ \ \ \ \ \ \ \ \ \ \ \ \ \ \ \ \ \ \ {\isasymT}\isactrlsub B\isactrlsub o\isactrlsub o\isactrlsub l\isactrlsub e\isactrlsub a\isactrlsub n\isactrlsub P\isactrlsub a\isactrlsub r\isactrlsub a\isactrlsub m\isactrlsub e\isactrlsub t\isactrlsub e\isactrlsub r\ {\isasymRightarrow}\ {\isacharprime}{\kern0pt}a{\isachardoublequoteclose}\ \isakeywordTWO{where}\isanewline}%
\SNIP{definition:selectBooleanParameter------3}{%
\ \ {\isachardoublequoteopen}select\isactrlsub B\isactrlsub o\isactrlsub o\isactrlsub l\isactrlsub e\isactrlsub a\isactrlsub n\isactrlsub P\isactrlsub a\isactrlsub r\isactrlsub a\isactrlsub m\isactrlsub e\isactrlsub t\isactrlsub e\isactrlsub r{\isasymV}{\isasymA}{\isasymL}{\isasymU}{\isasymE}\ f\ {\isasymequiv}\ {\isacharparenleft}{\kern0pt}{\isasymlambda}\ X{\isacharcolon}{\kern0pt}{\isacharcolon}{\kern0pt}{\isasymT}\isactrlsub B\isactrlsub o\isactrlsub o\isactrlsub l\isactrlsub e\isactrlsub a\isactrlsub n\isactrlsub P\isactrlsub a\isactrlsub r\isactrlsub a\isactrlsub m\isactrlsub e\isactrlsub t\isactrlsub e\isactrlsub r{\isachardot}{\kern0pt}\isanewline}%
\SNIP{definition:selectBooleanParameter------4}{%
\ \ \ \ \ \ case\ X\ of\isanewline}%
\SNIP{definition:selectBooleanParameter------5}{%
\ \ \ \ \ \ \ \ {\isacharparenleft}{\kern0pt}mk\isactrlsub B\isactrlsub o\isactrlsub o\isactrlsub l\isactrlsub e\isactrlsub a\isactrlsub n\isactrlsub P\isactrlsub a\isactrlsub r\isactrlsub a\isactrlsub m\isactrlsub e\isactrlsub t\isactrlsub e\isactrlsub r\ {\isacharparenleft}{\kern0pt}{\isacharunderscore}{\kern0pt}{\isacharcolon}{\kern0pt}{\isacharcolon}{\kern0pt}oid{\isacharparenright}{\kern0pt}\ {\isacharunderscore}{\kern0pt}\ {\isacharunderscore}{\kern0pt}\ {\isacharunderscore}{\kern0pt}\ {\isasymbottom}{\isacharparenright}{\kern0pt}\ \ \ {\isasymRightarrow}\ null\ {\isacharbar}{\kern0pt}\isanewline}%
\SNIP{definition:selectBooleanParameter------6}{%
\ \ \ \ \ \ \ \ {\isacharparenleft}{\kern0pt}mk\isactrlsub B\isactrlsub o\isactrlsub o\isactrlsub l\isactrlsub e\isactrlsub a\isactrlsub n\isactrlsub P\isactrlsub a\isactrlsub r\isactrlsub a\isactrlsub m\isactrlsub e\isactrlsub t\isactrlsub e\isactrlsub r\ {\isacharparenleft}{\kern0pt}{\isacharunderscore}{\kern0pt}{\isacharcolon}{\kern0pt}{\isacharcolon}{\kern0pt}oid{\isacharparenright}{\kern0pt}\ {\isacharunderscore}{\kern0pt}\ {\isacharunderscore}{\kern0pt}\ {\isacharunderscore}{\kern0pt}\ {\isasymlfloor}mb{\isacharcolon}{\kern0pt}{\isacharcolon}{\kern0pt}bool{\isasymrfloor}{\isacharparenright}{\kern0pt}\ {\isasymRightarrow}\isanewline}%
\SNIP{definition:selectBooleanParameter------7}{%
\ \ \ \ \ \ \ \ \ \ f\ {\isacharparenleft}{\kern0pt}{\isasymlambda}\ {\isacharparenleft}{\kern0pt}x{\isacharcolon}{\kern0pt}{\isacharcolon}{\kern0pt}{\isacharprime}{\kern0pt}{\isasymalpha}{\isacharparenright}{\kern0pt}\ {\isacharparenleft}{\kern0pt}{\isacharunderscore}{\kern0pt}{\isacharcolon}{\kern0pt}{\isacharcolon}{\kern0pt}{\isacharprime}{\kern0pt}{\isasymbeta}{\isacharparenright}{\kern0pt}{\isachardot}{\kern0pt}\ {\isasymlfloor}{\isasymlfloor}x{\isasymrfloor}{\isasymrfloor}{\isacharparenright}{\kern0pt}\ mb{\isacharparenright}{\kern0pt}{\isachardoublequoteclose}}%
\SNIP{definition:selectCAD-Model---0}{%
\setisabellecontext{Brake{\isacharunderscore}{\kern0pt}System}%
\isakeywordONE{definition}\isamarkupfalse%
\ select\isactrlsub C\isactrlsub A\isactrlsub D\isactrlsub {\isacharunderscore}{\kern0pt}\isactrlsub M\isactrlsub o\isactrlsub d\isactrlsub e\isactrlsub l{\isasymI}{\isasymD}\ {\isacharcolon}{\kern0pt}{\isacharcolon}{\kern0pt}\ {\isachardoublequoteopen}{\isacharparenleft}{\kern0pt}{\isacharparenleft}{\kern0pt}{\isacharprime}{\kern0pt}{\isasymalpha}\ {\isasymRightarrow}\ {\isacharprime}{\kern0pt}{\isasymbeta}\ {\isasymRightarrow}\ {\isasymlangle}{\isasymlangle}{\isacharprime}{\kern0pt}{\isasymalpha}{\isasymrangle}\isactrlsub {\isasymbottom}{\isasymrangle}\isactrlsub {\isasymbottom}{\isacharparenright}{\kern0pt}\ {\isasymRightarrow}\isanewline}%
\SNIP{definition:selectCAD-Model---1}{%
\ \ \ \ \ \ \ \ \ \ \ \ \ \ \ \ \ \ \ \ \ \ \ \ \ \ \ \ \ \ \ \ \ \ \ \ string\ {\isasymRightarrow}\ {\isacharprime}{\kern0pt}a{\isacharcolon}{\kern0pt}{\isacharcolon}{\kern0pt}null{\isacharparenright}{\kern0pt}\ {\isasymRightarrow}\isanewline}%
\SNIP{definition:selectCAD-Model---2}{%
\ \ \ \ \ \ \ \ \ \ \ \ \ \ \ \ \ \ \ \ \ \ \ \ \ \ \ \ \ \ \ \ \ \ {\isasymT}\isactrlsub C\isactrlsub A\isactrlsub D\isactrlsub {\isacharunderscore}{\kern0pt}\isactrlsub M\isactrlsub o\isactrlsub d\isactrlsub e\isactrlsub l\ {\isasymRightarrow}\ {\isacharprime}{\kern0pt}a{\isachardoublequoteclose}\ \isakeywordTWO{where}\isanewline}%
\SNIP{definition:selectCAD-Model---3}{%
\ \ {\isachardoublequoteopen}select\isactrlsub C\isactrlsub A\isactrlsub D\isactrlsub {\isacharunderscore}{\kern0pt}\isactrlsub M\isactrlsub o\isactrlsub d\isactrlsub e\isactrlsub l{\isasymI}{\isasymD}\ f\ {\isasymequiv}\ {\isacharparenleft}{\kern0pt}{\isasymlambda}\ X{\isacharcolon}{\kern0pt}{\isacharcolon}{\kern0pt}{\isasymT}\isactrlsub C\isactrlsub A\isactrlsub D\isactrlsub {\isacharunderscore}{\kern0pt}\isactrlsub M\isactrlsub o\isactrlsub d\isactrlsub e\isactrlsub l{\isachardot}{\kern0pt}\isanewline}%
\SNIP{definition:selectCAD-Model---4}{%
\ \ \ \ \ \ case\ X\ of\isanewline}%
\SNIP{definition:selectCAD-Model---5}{%
\ \ \ \ \ \ \ \ {\isacharparenleft}{\kern0pt}mk\isactrlsub C\isactrlsub A\isactrlsub D\isactrlsub {\isacharunderscore}{\kern0pt}\isactrlsub M\isactrlsub o\isactrlsub d\isactrlsub e\isactrlsub l\ {\isacharparenleft}{\kern0pt}{\isacharunderscore}{\kern0pt}{\isacharcolon}{\kern0pt}{\isacharcolon}{\kern0pt}oid{\isacharparenright}{\kern0pt}\ {\isasymbottom}\ {\isacharunderscore}{\kern0pt}{\isacharparenright}{\kern0pt}\ \ \ {\isasymRightarrow}\ null\ {\isacharbar}{\kern0pt}\isanewline}%
\SNIP{definition:selectCAD-Model---6}{%
\ \ \ \ \ \ \ \ {\isacharparenleft}{\kern0pt}mk\isactrlsub C\isactrlsub A\isactrlsub D\isactrlsub {\isacharunderscore}{\kern0pt}\isactrlsub M\isactrlsub o\isactrlsub d\isactrlsub e\isactrlsub l\ {\isacharparenleft}{\kern0pt}{\isacharunderscore}{\kern0pt}{\isacharcolon}{\kern0pt}{\isacharcolon}{\kern0pt}oid{\isacharparenright}{\kern0pt}\ {\isasymlfloor}mb{\isacharcolon}{\kern0pt}{\isacharcolon}{\kern0pt}string{\isasymrfloor}\ {\isacharunderscore}{\kern0pt}{\isacharparenright}{\kern0pt}\ {\isasymRightarrow}\isanewline}%
\SNIP{definition:selectCAD-Model---7}{%
\ \ \ \ \ \ \ \ \ \ f\ {\isacharparenleft}{\kern0pt}{\isasymlambda}\ {\isacharparenleft}{\kern0pt}x{\isacharcolon}{\kern0pt}{\isacharcolon}{\kern0pt}{\isacharprime}{\kern0pt}{\isasymalpha}{\isacharparenright}{\kern0pt}\ {\isacharparenleft}{\kern0pt}{\isacharunderscore}{\kern0pt}{\isacharcolon}{\kern0pt}{\isacharcolon}{\kern0pt}{\isacharprime}{\kern0pt}{\isasymbeta}{\isacharparenright}{\kern0pt}{\isachardot}{\kern0pt}\ {\isasymlfloor}{\isasymlfloor}x{\isasymrfloor}{\isasymrfloor}{\isacharparenright}{\kern0pt}\ mb{\isacharparenright}{\kern0pt}{\isachardoublequoteclose}}%
\SNIP{definition:selectCAD-Model-----0}{%
\setisabellecontext{Brake{\isacharunderscore}{\kern0pt}System}%
\isakeywordONE{definition}\isamarkupfalse%
\ select\isactrlsub C\isactrlsub A\isactrlsub D\isactrlsub {\isacharunderscore}{\kern0pt}\isactrlsub M\isactrlsub o\isactrlsub d\isactrlsub e\isactrlsub l{\isasymN}{\isasymA}{\isasymM}{\isasymE}\ {\isacharcolon}{\kern0pt}{\isacharcolon}{\kern0pt}\ {\isachardoublequoteopen}{\isacharparenleft}{\kern0pt}{\isacharparenleft}{\kern0pt}{\isacharprime}{\kern0pt}{\isasymalpha}\ {\isasymRightarrow}\ {\isacharprime}{\kern0pt}{\isasymbeta}\ {\isasymRightarrow}\ {\isasymlangle}{\isasymlangle}{\isacharprime}{\kern0pt}{\isasymalpha}{\isasymrangle}\isactrlsub {\isasymbottom}{\isasymrangle}\isactrlsub {\isasymbottom}{\isacharparenright}{\kern0pt}\ {\isasymRightarrow}\isanewline}%
\SNIP{definition:selectCAD-Model-----1}{%
\ \ \ \ \ \ \ \ \ \ \ \ \ \ \ \ \ \ \ \ \ \ \ \ \ \ \ \ \ \ \ \ \ \ \ \ \ \ \ \ string\ {\isasymRightarrow}\ {\isacharprime}{\kern0pt}a{\isacharcolon}{\kern0pt}{\isacharcolon}{\kern0pt}null{\isacharparenright}{\kern0pt}\ {\isasymRightarrow}\isanewline}%
\SNIP{definition:selectCAD-Model-----2}{%
\ \ \ \ \ \ \ \ \ \ \ \ \ \ \ \ \ \ \ \ \ \ \ \ \ \ \ \ \ \ \ \ \ \ \ \ \ \ {\isasymT}\isactrlsub C\isactrlsub A\isactrlsub D\isactrlsub {\isacharunderscore}{\kern0pt}\isactrlsub M\isactrlsub o\isactrlsub d\isactrlsub e\isactrlsub l\ {\isasymRightarrow}\ {\isacharprime}{\kern0pt}a{\isachardoublequoteclose}\ \isakeywordTWO{where}\isanewline}%
\SNIP{definition:selectCAD-Model-----3}{%
\ \ {\isachardoublequoteopen}select\isactrlsub C\isactrlsub A\isactrlsub D\isactrlsub {\isacharunderscore}{\kern0pt}\isactrlsub M\isactrlsub o\isactrlsub d\isactrlsub e\isactrlsub l{\isasymN}{\isasymA}{\isasymM}{\isasymE}\ f\ {\isasymequiv}\ {\isacharparenleft}{\kern0pt}{\isasymlambda}\ X{\isacharcolon}{\kern0pt}{\isacharcolon}{\kern0pt}{\isasymT}\isactrlsub C\isactrlsub A\isactrlsub D\isactrlsub {\isacharunderscore}{\kern0pt}\isactrlsub M\isactrlsub o\isactrlsub d\isactrlsub e\isactrlsub l{\isachardot}{\kern0pt}\isanewline}%
\SNIP{definition:selectCAD-Model-----4}{%
\ \ \ \ \ \ case\ X\ of\isanewline}%
\SNIP{definition:selectCAD-Model-----5}{%
\ \ \ \ \ \ \ \ {\isacharparenleft}{\kern0pt}mk\isactrlsub C\isactrlsub A\isactrlsub D\isactrlsub {\isacharunderscore}{\kern0pt}\isactrlsub M\isactrlsub o\isactrlsub d\isactrlsub e\isactrlsub l\ {\isacharparenleft}{\kern0pt}{\isacharunderscore}{\kern0pt}{\isacharcolon}{\kern0pt}{\isacharcolon}{\kern0pt}oid{\isacharparenright}{\kern0pt}\ {\isacharunderscore}{\kern0pt}\ {\isasymbottom}{\isacharparenright}{\kern0pt}\ \ \ {\isasymRightarrow}\ null\ {\isacharbar}{\kern0pt}\isanewline}%
\SNIP{definition:selectCAD-Model-----6}{%
\ \ \ \ \ \ \ \ {\isacharparenleft}{\kern0pt}mk\isactrlsub C\isactrlsub A\isactrlsub D\isactrlsub {\isacharunderscore}{\kern0pt}\isactrlsub M\isactrlsub o\isactrlsub d\isactrlsub e\isactrlsub l\ {\isacharparenleft}{\kern0pt}{\isacharunderscore}{\kern0pt}{\isacharcolon}{\kern0pt}{\isacharcolon}{\kern0pt}oid{\isacharparenright}{\kern0pt}\ {\isacharunderscore}{\kern0pt}\ {\isasymlfloor}mb{\isacharcolon}{\kern0pt}{\isacharcolon}{\kern0pt}string{\isasymrfloor}{\isacharparenright}{\kern0pt}\ {\isasymRightarrow}\isanewline}%
\SNIP{definition:selectCAD-Model-----7}{%
\ \ \ \ \ \ \ \ \ \ f\ {\isacharparenleft}{\kern0pt}{\isasymlambda}\ {\isacharparenleft}{\kern0pt}x{\isacharcolon}{\kern0pt}{\isacharcolon}{\kern0pt}{\isacharprime}{\kern0pt}{\isasymalpha}{\isacharparenright}{\kern0pt}\ {\isacharparenleft}{\kern0pt}{\isacharunderscore}{\kern0pt}{\isacharcolon}{\kern0pt}{\isacharcolon}{\kern0pt}{\isacharprime}{\kern0pt}{\isasymbeta}{\isacharparenright}{\kern0pt}{\isachardot}{\kern0pt}\ {\isasymlfloor}{\isasymlfloor}x{\isasymrfloor}{\isasymrfloor}{\isacharparenright}{\kern0pt}\ mb{\isacharparenright}{\kern0pt}{\isachardoublequoteclose}}%
\SNIP{text:68efbd-0}{%
\setisabellecontext{Brake{\isacharunderscore}{\kern0pt}System}%
CAD{\isacharunderscore}{\kern0pt}Model's containment association {\isasymN}{\isasymA}{\isasymM}{\isasymE}{\isasymS}{\isasymP}{\isasymA}{\isasymC}{\isasymE}{\isasymS} to Namespace\isamarkuptrue%
}%
\SNIP{definition:selectCAD-Model-----------0}{%
\setisabellecontext{Brake{\isacharunderscore}{\kern0pt}System}%
\isakeywordONE{definition}\isamarkupfalse%
\ select\isactrlsub C\isactrlsub A\isactrlsub D\isactrlsub {\isacharunderscore}{\kern0pt}\isactrlsub M\isactrlsub o\isactrlsub d\isactrlsub e\isactrlsub l{\isasymN}{\isasymA}{\isasymM}{\isasymE}{\isasymS}{\isasymP}{\isasymA}{\isasymC}{\isasymE}{\isasymS}\ {\isacharcolon}{\kern0pt}{\isacharcolon}{\kern0pt}\ {\isachardoublequoteopen}{\isacharparenleft}{\kern0pt}{\isacharparenleft}{\kern0pt}{\isacharprime}{\kern0pt}{\isasymalpha}\ {\isasymRightarrow}\ {\isacharprime}{\kern0pt}{\isasymbeta}\ {\isasymRightarrow}\ {\isasymlangle}{\isasymlangle}{\isacharprime}{\kern0pt}{\isasymalpha}{\isasymrangle}\isactrlsub {\isasymbottom}{\isasymrangle}\isactrlsub {\isasymbottom}{\isacharparenright}{\kern0pt}\ {\isasymRightarrow}\isanewline}%
\SNIP{definition:selectCAD-Model-----------1}{%
\ \ \ \ \ \ \ \ \ \ \ \ \ \ \ \ \ \ \ \ \ \ \ \ \ \ \ \ \ \ \ \ \ \ \ \ \ \ \ \ \ \ \ \ \ \ \ \ {\isacharprime}{\kern0pt}b\ {\isasymRightarrow}\ {\isacharparenleft}{\kern0pt}{\isacharprime}{\kern0pt}{\isasymAA}{\isacharcomma}{\kern0pt}{\isacharprime}{\kern0pt}a{\isacharcolon}{\kern0pt}{\isacharcolon}{\kern0pt}null{\isacharparenright}{\kern0pt}\ val{\isacharparenright}{\kern0pt}\ {\isasymRightarrow}\isanewline}%
\SNIP{definition:selectCAD-Model-----------2}{%
\ \ \ \ \ \ \ \ \ \ \ \ \ \ \ \ \ \ \ \ \ \ \ \ \ \ \ \ \ \ \ \ \ \ \ \ \ \ \ \ \ \ \ \ \ \ {\isacharprime}{\kern0pt}b\ list\ {\isasymRightarrow}\ {\isacharparenleft}{\kern0pt}{\isacharprime}{\kern0pt}{\isasymAA}{\isacharcomma}{\kern0pt}{\isacharprime}{\kern0pt}a{\isacharparenright}{\kern0pt}\ Set{\isachardoublequoteclose}\ \isakeywordTWO{where}\isanewline}%
\SNIP{definition:selectCAD-Model-----------3}{%
\ \ {\isachardoublequoteopen}select\isactrlsub C\isactrlsub A\isactrlsub D\isactrlsub {\isacharunderscore}{\kern0pt}\isactrlsub M\isactrlsub o\isactrlsub d\isactrlsub e\isactrlsub l{\isasymN}{\isasymA}{\isasymM}{\isasymE}{\isasymS}{\isasymP}{\isasymA}{\isasymC}{\isasymE}{\isasymS}\ f\ {\isasymequiv}\ select{\isacharunderscore}{\kern0pt}object\isactrlsub S\isactrlsub e\isactrlsub t\ {\isacharparenleft}{\kern0pt}f\ {\isacharparenleft}{\kern0pt}{\isasymlambda}\ {\isacharparenleft}{\kern0pt}x{\isacharcolon}{\kern0pt}{\isacharcolon}{\kern0pt}{\isacharprime}{\kern0pt}{\isasymalpha}{\isacharparenright}{\kern0pt}\ {\isacharparenleft}{\kern0pt}{\isacharunderscore}{\kern0pt}{\isacharcolon}{\kern0pt}{\isacharcolon}{\kern0pt}{\isacharprime}{\kern0pt}{\isasymbeta}{\isacharparenright}{\kern0pt}{\isachardot}{\kern0pt}\ {\isasymlfloor}{\isasymlfloor}x{\isasymrfloor}{\isasymrfloor}{\isacharparenright}{\kern0pt}{\isacharparenright}{\kern0pt}{\isachardoublequoteclose}}%
\SNIP{definition:selectBrakeSystem------------------0}{%
\setisabellecontext{Brake{\isacharunderscore}{\kern0pt}System}%
\isakeywordONE{definition}\isamarkupfalse%
\ select\isactrlsub B\isactrlsub r\isactrlsub a\isactrlsub k\isactrlsub e\isactrlsub S\isactrlsub y\isactrlsub s\isactrlsub t\isactrlsub e\isactrlsub m{\isasymS}{\isasymP}{\isasymE}{\isasymC}{\isasymI}{\isasymF}{\isasymI}{\isasymC}{\isasymA}{\isasymT}{\isasymI}{\isasymO}{\isasymN}{\isasymT}{\isasymY}{\isasymP}{\isasymE}\ {\isacharcolon}{\kern0pt}{\isacharcolon}{\kern0pt}\ {\isachardoublequoteopen}{\isacharparenleft}{\kern0pt}{\isacharparenleft}{\kern0pt}{\isacharprime}{\kern0pt}{\isasymalpha}\ {\isasymRightarrow}\ {\isacharprime}{\kern0pt}{\isasymbeta}\ {\isasymRightarrow}\isanewline}%
\SNIP{definition:selectBrakeSystem------------------1}{%
\ \ \ \ \ \ \ \ \ \ \ \ \ \ \ \ \ \ \ \ \ \ \ \ \ \ \ \ \ \ \ \ \ \ \ \ \ \ \ \ \ \ \ \ \ \ \ \ \ \ \ \ \ \ \ \ \ \ {\isasymlangle}{\isasymlangle}{\isacharprime}{\kern0pt}{\isasymalpha}{\isasymrangle}\isactrlsub {\isasymbottom}{\isasymrangle}\isactrlsub {\isasymbottom}{\isacharparenright}{\kern0pt}\ {\isasymRightarrow}\isanewline}%
\SNIP{definition:selectBrakeSystem------------------2}{%
\ \ \ \ \ \ \ \ \ \ \ \ \ \ \ \ \ \ \ \ \ \ \ \ \ \ \ \ \ \ \ \ \ \ \ \ \ \ \ \ \ \ \ \ \ \ \ \ \ \ \ \ \ \ \ \ string\ {\isasymRightarrow}\ {\isacharprime}{\kern0pt}a{\isacharcolon}{\kern0pt}{\isacharcolon}{\kern0pt}null{\isacharparenright}{\kern0pt}\ {\isasymRightarrow}\isanewline}%
\SNIP{definition:selectBrakeSystem------------------3}{%
\ \ \ \ \ \ \ \ \ \ \ \ \ \ \ \ \ \ \ \ \ \ \ \ \ \ \ \ \ \ \ \ \ \ \ \ \ \ \ \ \ \ \ \ \ \ \ \ \ \ \ \ \ \ {\isasymT}\isactrlsub B\isactrlsub r\isactrlsub a\isactrlsub k\isactrlsub e\isactrlsub S\isactrlsub y\isactrlsub s\isactrlsub t\isactrlsub e\isactrlsub m\ {\isasymRightarrow}\ {\isacharprime}{\kern0pt}a{\isachardoublequoteclose}\ \isakeywordTWO{where}\isanewline}%
\SNIP{definition:selectBrakeSystem------------------4}{%
\ \ {\isachardoublequoteopen}select\isactrlsub B\isactrlsub r\isactrlsub a\isactrlsub k\isactrlsub e\isactrlsub S\isactrlsub y\isactrlsub s\isactrlsub t\isactrlsub e\isactrlsub m{\isasymS}{\isasymP}{\isasymE}{\isasymC}{\isasymI}{\isasymF}{\isasymI}{\isasymC}{\isasymA}{\isasymT}{\isasymI}{\isasymO}{\isasymN}{\isasymT}{\isasymY}{\isasymP}{\isasymE}\ f\ {\isasymequiv}\ {\isacharparenleft}{\kern0pt}{\isasymlambda}\ X{\isacharcolon}{\kern0pt}{\isacharcolon}{\kern0pt}{\isasymT}\isactrlsub B\isactrlsub r\isactrlsub a\isactrlsub k\isactrlsub e\isactrlsub S\isactrlsub y\isactrlsub s\isactrlsub t\isactrlsub e\isactrlsub m{\isachardot}{\kern0pt}\isanewline}%
\SNIP{definition:selectBrakeSystem------------------5}{%
\ \ \ \ \ \ case\ X\ of\isanewline}%
\SNIP{definition:selectBrakeSystem------------------6}{%
\ \ \ \ \ \ \ \ {\isacharparenleft}{\kern0pt}mk\isactrlsub B\isactrlsub r\isactrlsub a\isactrlsub k\isactrlsub e\isactrlsub S\isactrlsub y\isactrlsub s\isactrlsub t\isactrlsub e\isactrlsub m\ {\isacharparenleft}{\kern0pt}{\isacharunderscore}{\kern0pt}{\isacharcolon}{\kern0pt}{\isacharcolon}{\kern0pt}oid{\isacharparenright}{\kern0pt}\ {\isasymbottom}\ {\isacharunderscore}{\kern0pt}{\isacharparenright}{\kern0pt}\ \ \ {\isasymRightarrow}\ null\ {\isacharbar}{\kern0pt}\isanewline}%
\SNIP{definition:selectBrakeSystem------------------7}{%
\ \ \ \ \ \ \ \ {\isacharparenleft}{\kern0pt}mk\isactrlsub B\isactrlsub r\isactrlsub a\isactrlsub k\isactrlsub e\isactrlsub S\isactrlsub y\isactrlsub s\isactrlsub t\isactrlsub e\isactrlsub m\ {\isacharparenleft}{\kern0pt}{\isacharunderscore}{\kern0pt}{\isacharcolon}{\kern0pt}{\isacharcolon}{\kern0pt}oid{\isacharparenright}{\kern0pt}\ {\isasymlfloor}mb{\isacharcolon}{\kern0pt}{\isacharcolon}{\kern0pt}string{\isasymrfloor}\ {\isacharunderscore}{\kern0pt}{\isacharparenright}{\kern0pt}\ {\isasymRightarrow}\isanewline}%
\SNIP{definition:selectBrakeSystem------------------8}{%
\ \ \ \ \ \ \ \ \ \ f\ {\isacharparenleft}{\kern0pt}{\isasymlambda}\ {\isacharparenleft}{\kern0pt}x{\isacharcolon}{\kern0pt}{\isacharcolon}{\kern0pt}{\isacharprime}{\kern0pt}{\isasymalpha}{\isacharparenright}{\kern0pt}\ {\isacharparenleft}{\kern0pt}{\isacharunderscore}{\kern0pt}{\isacharcolon}{\kern0pt}{\isacharcolon}{\kern0pt}{\isacharprime}{\kern0pt}{\isasymbeta}{\isacharparenright}{\kern0pt}{\isachardot}{\kern0pt}\ {\isasymlfloor}{\isasymlfloor}x{\isasymrfloor}{\isasymrfloor}{\isacharparenright}{\kern0pt}\ mb{\isacharparenright}{\kern0pt}{\isachardoublequoteclose}}%
\SNIP{definition:selectBrakeSystem-------------0}{%
\setisabellecontext{Brake{\isacharunderscore}{\kern0pt}System}%
\isakeywordONE{definition}\isamarkupfalse%
\ select\isactrlsub B\isactrlsub r\isactrlsub a\isactrlsub k\isactrlsub e\isactrlsub S\isactrlsub y\isactrlsub s\isactrlsub t\isactrlsub e\isactrlsub m{\isasymI}{\isasymN}{\isasymS}{\isasymT}{\isasymA}{\isasymN}{\isasymC}{\isasymE}{\isasymN}{\isasymA}{\isasymM}{\isasymE}\ {\isacharcolon}{\kern0pt}{\isacharcolon}{\kern0pt}\ {\isachardoublequoteopen}{\isacharparenleft}{\kern0pt}{\isacharparenleft}{\kern0pt}{\isacharprime}{\kern0pt}{\isasymalpha}\ {\isasymRightarrow}\ {\isacharprime}{\kern0pt}{\isasymbeta}\ {\isasymRightarrow}\ {\isasymlangle}{\isasymlangle}{\isacharprime}{\kern0pt}{\isasymalpha}{\isasymrangle}\isactrlsub {\isasymbottom}{\isasymrangle}\isactrlsub {\isasymbottom}{\isacharparenright}{\kern0pt}\ {\isasymRightarrow}\isanewline}%
\SNIP{definition:selectBrakeSystem-------------1}{%
\ \ \ \ \ \ \ \ \ \ \ \ \ \ \ \ \ \ \ \ \ \ \ \ \ \ \ \ \ \ \ \ \ \ \ \ \ \ \ \ \ \ \ \ \ \ \ \ \ \ \ \ string\ {\isasymRightarrow}\ {\isacharprime}{\kern0pt}a{\isacharcolon}{\kern0pt}{\isacharcolon}{\kern0pt}null{\isacharparenright}{\kern0pt}\ {\isasymRightarrow}\isanewline}%
\SNIP{definition:selectBrakeSystem-------------2}{%
\ \ \ \ \ \ \ \ \ \ \ \ \ \ \ \ \ \ \ \ \ \ \ \ \ \ \ \ \ \ \ \ \ \ \ \ \ \ \ \ \ \ \ \ \ \ \ \ \ \ {\isasymT}\isactrlsub B\isactrlsub r\isactrlsub a\isactrlsub k\isactrlsub e\isactrlsub S\isactrlsub y\isactrlsub s\isactrlsub t\isactrlsub e\isactrlsub m\ {\isasymRightarrow}\ {\isacharprime}{\kern0pt}a{\isachardoublequoteclose}\ \isakeywordTWO{where}\isanewline}%
\SNIP{definition:selectBrakeSystem-------------3}{%
\ \ {\isachardoublequoteopen}select\isactrlsub B\isactrlsub r\isactrlsub a\isactrlsub k\isactrlsub e\isactrlsub S\isactrlsub y\isactrlsub s\isactrlsub t\isactrlsub e\isactrlsub m{\isasymI}{\isasymN}{\isasymS}{\isasymT}{\isasymA}{\isasymN}{\isasymC}{\isasymE}{\isasymN}{\isasymA}{\isasymM}{\isasymE}\ f\ {\isasymequiv}\ {\isacharparenleft}{\kern0pt}{\isasymlambda}\ X{\isacharcolon}{\kern0pt}{\isacharcolon}{\kern0pt}{\isasymT}\isactrlsub B\isactrlsub r\isactrlsub a\isactrlsub k\isactrlsub e\isactrlsub S\isactrlsub y\isactrlsub s\isactrlsub t\isactrlsub e\isactrlsub m{\isachardot}{\kern0pt}\isanewline}%
\SNIP{definition:selectBrakeSystem-------------4}{%
\ \ \ \ \ \ case\ X\ of\isanewline}%
\SNIP{definition:selectBrakeSystem-------------5}{%
\ \ \ \ \ \ \ \ {\isacharparenleft}{\kern0pt}mk\isactrlsub B\isactrlsub r\isactrlsub a\isactrlsub k\isactrlsub e\isactrlsub S\isactrlsub y\isactrlsub s\isactrlsub t\isactrlsub e\isactrlsub m\ {\isacharparenleft}{\kern0pt}{\isacharunderscore}{\kern0pt}{\isacharcolon}{\kern0pt}{\isacharcolon}{\kern0pt}oid{\isacharparenright}{\kern0pt}\ {\isacharunderscore}{\kern0pt}\ {\isasymbottom}{\isacharparenright}{\kern0pt}\ \ \ {\isasymRightarrow}\ null\ {\isacharbar}{\kern0pt}\isanewline}%
\SNIP{definition:selectBrakeSystem-------------6}{%
\ \ \ \ \ \ \ \ {\isacharparenleft}{\kern0pt}mk\isactrlsub B\isactrlsub r\isactrlsub a\isactrlsub k\isactrlsub e\isactrlsub S\isactrlsub y\isactrlsub s\isactrlsub t\isactrlsub e\isactrlsub m\ {\isacharparenleft}{\kern0pt}{\isacharunderscore}{\kern0pt}{\isacharcolon}{\kern0pt}{\isacharcolon}{\kern0pt}oid{\isacharparenright}{\kern0pt}\ {\isacharunderscore}{\kern0pt}\ {\isasymlfloor}mb{\isacharcolon}{\kern0pt}{\isacharcolon}{\kern0pt}string{\isasymrfloor}{\isacharparenright}{\kern0pt}\ {\isasymRightarrow}\isanewline}%
\SNIP{definition:selectBrakeSystem-------------7}{%
\ \ \ \ \ \ \ \ \ \ f\ {\isacharparenleft}{\kern0pt}{\isasymlambda}\ {\isacharparenleft}{\kern0pt}x{\isacharcolon}{\kern0pt}{\isacharcolon}{\kern0pt}{\isacharprime}{\kern0pt}{\isasymalpha}{\isacharparenright}{\kern0pt}\ {\isacharparenleft}{\kern0pt}{\isacharunderscore}{\kern0pt}{\isacharcolon}{\kern0pt}{\isacharcolon}{\kern0pt}{\isacharprime}{\kern0pt}{\isasymbeta}{\isacharparenright}{\kern0pt}{\isachardot}{\kern0pt}\ {\isasymlfloor}{\isasymlfloor}x{\isasymrfloor}{\isasymrfloor}{\isacharparenright}{\kern0pt}\ mb{\isacharparenright}{\kern0pt}{\isachardoublequoteclose}}%
\SNIP{text:8d35df-0}{%
\setisabellecontext{Brake{\isacharunderscore}{\kern0pt}System}%
BrakeSystem's containment association {\isasymB}{\isasymR}{\isasymA}{\isasymK}{\isasymE}{\isasymC}{\isasymO}{\isasymM}{\isasymP}{\isasymO}{\isasymN}{\isasymE}{\isasymN}{\isasymT}{\isasymS} to BrakeComponent\isamarkuptrue%
}%
\SNIP{definition:selectBrakeSystem----------------0}{%
\setisabellecontext{Brake{\isacharunderscore}{\kern0pt}System}%
\isakeywordONE{definition}\isamarkupfalse%
\ select\isactrlsub B\isactrlsub r\isactrlsub a\isactrlsub k\isactrlsub e\isactrlsub S\isactrlsub y\isactrlsub s\isactrlsub t\isactrlsub e\isactrlsub m{\isasymB}{\isasymR}{\isasymA}{\isasymK}{\isasymE}{\isasymC}{\isasymO}{\isasymM}{\isasymP}{\isasymO}{\isasymN}{\isasymE}{\isasymN}{\isasymT}{\isasymS}\ {\isacharcolon}{\kern0pt}{\isacharcolon}{\kern0pt}\ {\isachardoublequoteopen}{\isacharparenleft}{\kern0pt}{\isacharparenleft}{\kern0pt}{\isacharprime}{\kern0pt}{\isasymalpha}\ {\isasymRightarrow}\ {\isacharprime}{\kern0pt}{\isasymbeta}\ {\isasymRightarrow}\isanewline}%
\SNIP{definition:selectBrakeSystem----------------1}{%
\ \ \ \ \ \ \ \ \ \ \ \ \ \ \ \ \ \ \ \ \ \ \ \ \ \ \ \ \ \ \ \ \ \ \ \ \ \ \ \ \ \ \ \ \ \ \ \ \ \ \ \ \ \ \ \ \ \ {\isasymlangle}{\isasymlangle}{\isacharprime}{\kern0pt}{\isasymalpha}{\isasymrangle}\isactrlsub {\isasymbottom}{\isasymrangle}\isactrlsub {\isasymbottom}{\isacharparenright}{\kern0pt}\ {\isasymRightarrow}\isanewline}%
\SNIP{definition:selectBrakeSystem----------------2}{%
\ \ \ \ \ \ \ \ \ \ \ \ \ \ \ \ \ \ \ \ \ \ \ \ \ \ \ \ \ \ \ \ \ \ \ \ \ \ \ \ \ \ \ \ \ \ \ \ \ \ \ \ \ \ \ \ {\isacharprime}{\kern0pt}b\ {\isasymRightarrow}\ {\isacharparenleft}{\kern0pt}{\isacharprime}{\kern0pt}{\isasymAA}{\isacharcomma}{\kern0pt}{\isacharprime}{\kern0pt}a{\isacharcolon}{\kern0pt}{\isacharcolon}{\kern0pt}null{\isacharparenright}{\kern0pt}\ val{\isacharparenright}{\kern0pt}\ {\isasymRightarrow}\isanewline}%
\SNIP{definition:selectBrakeSystem----------------3}{%
\ \ \ \ \ \ \ \ \ \ \ \ \ \ \ \ \ \ \ \ \ \ \ \ \ \ \ \ \ \ \ \ \ \ \ \ \ \ \ \ \ \ \ \ \ \ \ \ \ \ \ \ \ \ {\isacharprime}{\kern0pt}b\ list\ {\isasymRightarrow}\ {\isacharparenleft}{\kern0pt}{\isacharprime}{\kern0pt}{\isasymAA}{\isacharcomma}{\kern0pt}{\isacharprime}{\kern0pt}a{\isacharparenright}{\kern0pt}\ Set{\isachardoublequoteclose}\ \isakeywordTWO{where}\isanewline}%
\SNIP{definition:selectBrakeSystem----------------4}{%
\ \ {\isachardoublequoteopen}select\isactrlsub B\isactrlsub r\isactrlsub a\isactrlsub k\isactrlsub e\isactrlsub S\isactrlsub y\isactrlsub s\isactrlsub t\isactrlsub e\isactrlsub m{\isasymB}{\isasymR}{\isasymA}{\isasymK}{\isasymE}{\isasymC}{\isasymO}{\isasymM}{\isasymP}{\isasymO}{\isasymN}{\isasymE}{\isasymN}{\isasymT}{\isasymS}\ f\ {\isasymequiv}\ select{\isacharunderscore}{\kern0pt}object\isactrlsub S\isactrlsub e\isactrlsub t\ {\isacharparenleft}{\kern0pt}f\ {\isacharparenleft}{\kern0pt}{\isasymlambda}\ {\isacharparenleft}{\kern0pt}x{\isacharcolon}{\kern0pt}{\isacharcolon}{\kern0pt}{\isacharprime}{\kern0pt}{\isasymalpha}{\isacharparenright}{\kern0pt}\ {\isacharparenleft}{\kern0pt}{\isacharunderscore}{\kern0pt}{\isacharcolon}{\kern0pt}{\isacharcolon}{\kern0pt}{\isacharprime}{\kern0pt}{\isasymbeta}{\isacharparenright}{\kern0pt}{\isachardot}{\kern0pt}\ {\isasymlfloor}{\isasymlfloor}x{\isasymrfloor}{\isasymrfloor}{\isacharparenright}{\kern0pt}{\isacharparenright}{\kern0pt}{\isachardoublequoteclose}}%
\SNIP{subsubsection:ed3af0-0}{%
\setisabellecontext{Brake{\isacharunderscore}{\kern0pt}System}%
\isadelimdocument
\endisadelimdocument
\isatagdocument
Field Accessors\isamarkuptrue%
\endisatagdocument
\isadelimdocument
\endisadelimdocument
}%
\SNIP{definition:dotBrakeComponent------------------0}{%
\setisabellecontext{Brake{\isacharunderscore}{\kern0pt}System}%
\isakeywordONE{definition}\isamarkupfalse%
\ dot\isactrlsub B\isactrlsub r\isactrlsub a\isactrlsub k\isactrlsub e\isactrlsub C\isactrlsub o\isactrlsub m\isactrlsub p\isactrlsub o\isactrlsub n\isactrlsub e\isactrlsub n\isactrlsub t{\isasymS}{\isasymP}{\isasymE}{\isasymC}{\isasymI}{\isasymF}{\isasymI}{\isasymC}{\isasymA}{\isasymT}{\isasymI}{\isasymO}{\isasymN}{\isasymT}{\isasymY}{\isasymP}{\isasymE}\ {\isacharcolon}{\kern0pt}{\isacharcolon}{\kern0pt}\isanewline}%
\SNIP{definition:dotBrakeComponent------------------1}{%
\ \ {\isachardoublequoteopen}BrakeComponent\ {\isasymRightarrow}\ String{\isachardoublequoteclose}\isanewline}%
\SNIP{definition:dotBrakeComponent------------------2}{%
\ \ \ \ \ \ \ \ \ \ \ \ \ \ {\isacharparenleft}{\kern0pt}{\isachardoublequoteopen}{\isacharparenleft}{\kern0pt}{\isadigit{1}}{\isacharparenleft}{\kern0pt}{\isacharunderscore}{\kern0pt}{\isacharparenright}{\kern0pt}{\isachardot}{\kern0pt}specificationType\isactrlsub B\isactrlsub r\isactrlsub a\isactrlsub k\isactrlsub e\isactrlsub C\isactrlsub o\isactrlsub m\isactrlsub p\isactrlsub o\isactrlsub n\isactrlsub e\isactrlsub n\isactrlsub t{\isacharparenright}{\kern0pt}{\isachardoublequoteclose}\ {\isadigit{5}}{\isadigit{0}}{\isacharparenright}{\kern0pt}\ \isakeywordTWO{where}\isanewline}%
\SNIP{definition:dotBrakeComponent------------------3}{%
\ \ {\isachardoublequoteopen}{\isacharparenleft}{\kern0pt}X{\isacharparenright}{\kern0pt}{\isachardot}{\kern0pt}specificationType\isactrlsub B\isactrlsub r\isactrlsub a\isactrlsub k\isactrlsub e\isactrlsub C\isactrlsub o\isactrlsub m\isactrlsub p\isactrlsub o\isactrlsub n\isactrlsub e\isactrlsub n\isactrlsub t\ {\isasymequiv}\ eval{\isacharunderscore}{\kern0pt}extract\ X\isanewline}%
\SNIP{definition:dotBrakeComponent------------------4}{%
\ \ \ \ \ \ \ \ \ \ \ \ \ \ \ \ \ \ \ \ \ \ \ \ {\isacharparenleft}{\kern0pt}deref{\isacharunderscore}{\kern0pt}oid\isactrlsub B\isactrlsub r\isactrlsub a\isactrlsub k\isactrlsub e\isactrlsub C\isactrlsub o\isactrlsub m\isactrlsub p\isactrlsub o\isactrlsub n\isactrlsub e\isactrlsub n\isactrlsub t\ post\isactrlsub s\isactrlsub t\isactrlsub a\isactrlsub t\isactrlsub e\isanewline}%
\SNIP{definition:dotBrakeComponent------------------5}{%
\ \ \ \ \ \ \ \ \ \ \ \ \ \ \ \ \ \ \ \ \ \ \ \ \ \ {\isacharparenleft}{\kern0pt}select\isactrlsub B\isactrlsub r\isactrlsub a\isactrlsub k\isactrlsub e\isactrlsub C\isactrlsub o\isactrlsub m\isactrlsub p\isactrlsub o\isactrlsub n\isactrlsub e\isactrlsub n\isactrlsub t{\isasymS}{\isasymP}{\isasymE}{\isasymC}{\isasymI}{\isasymF}{\isasymI}{\isasymC}{\isasymA}{\isasymT}{\isasymI}{\isasymO}{\isasymN}{\isasymT}{\isasymY}{\isasymP}{\isasymE}\ reconst\isactrlsub {\isasymT}\isactrlsub {\isacharunderscore}{\kern0pt}\isactrlsub b\isactrlsub a\isactrlsub s\isactrlsub e{\isacharparenright}{\kern0pt}{\isacharparenright}{\kern0pt}{\isachardoublequoteclose}}%
\SNIP{definition:dotBrakeComponent-----------0}{%
\setisabellecontext{Brake{\isacharunderscore}{\kern0pt}System}%
\isakeywordONE{definition}\isamarkupfalse%
\ dot\isactrlsub B\isactrlsub r\isactrlsub a\isactrlsub k\isactrlsub e\isactrlsub C\isactrlsub o\isactrlsub m\isactrlsub p\isactrlsub o\isactrlsub n\isactrlsub e\isactrlsub n\isactrlsub t{\isasymO}{\isasymE}{\isasymM}{\isacharunderscore}{\kern0pt}{\isasymN}{\isasymU}{\isasymM}{\isasymB}{\isasymE}{\isasymR}\ {\isacharcolon}{\kern0pt}{\isacharcolon}{\kern0pt}\isanewline}%
\SNIP{definition:dotBrakeComponent-----------1}{%
\ \ {\isachardoublequoteopen}BrakeComponent\ {\isasymRightarrow}\ Integer{\isachardoublequoteclose}\isanewline}%
\SNIP{definition:dotBrakeComponent-----------2}{%
\ \ \ \ \ \ \ \ \ \ \ \ \ \ {\isacharparenleft}{\kern0pt}{\isachardoublequoteopen}{\isacharparenleft}{\kern0pt}{\isadigit{1}}{\isacharparenleft}{\kern0pt}{\isacharunderscore}{\kern0pt}{\isacharparenright}{\kern0pt}{\isachardot}{\kern0pt}OEM{\isacharprime}{\kern0pt}{\isacharunderscore}{\kern0pt}number\isactrlsub B\isactrlsub r\isactrlsub a\isactrlsub k\isactrlsub e\isactrlsub C\isactrlsub o\isactrlsub m\isactrlsub p\isactrlsub o\isactrlsub n\isactrlsub e\isactrlsub n\isactrlsub t{\isacharparenright}{\kern0pt}{\isachardoublequoteclose}\ {\isadigit{5}}{\isadigit{0}}{\isacharparenright}{\kern0pt}\ \isakeywordTWO{where}\isanewline}%
\SNIP{definition:dotBrakeComponent-----------3}{%
\ \ {\isachardoublequoteopen}{\isacharparenleft}{\kern0pt}X{\isacharparenright}{\kern0pt}{\isachardot}{\kern0pt}OEM{\isacharunderscore}{\kern0pt}number\isactrlsub B\isactrlsub r\isactrlsub a\isactrlsub k\isactrlsub e\isactrlsub C\isactrlsub o\isactrlsub m\isactrlsub p\isactrlsub o\isactrlsub n\isactrlsub e\isactrlsub n\isactrlsub t\ {\isasymequiv}\ eval{\isacharunderscore}{\kern0pt}extract\ X\isanewline}%
\SNIP{definition:dotBrakeComponent-----------4}{%
\ \ \ \ \ \ \ \ \ \ \ \ \ \ \ \ \ \ \ \ \ \ \ \ {\isacharparenleft}{\kern0pt}deref{\isacharunderscore}{\kern0pt}oid\isactrlsub B\isactrlsub r\isactrlsub a\isactrlsub k\isactrlsub e\isactrlsub C\isactrlsub o\isactrlsub m\isactrlsub p\isactrlsub o\isactrlsub n\isactrlsub e\isactrlsub n\isactrlsub t\ post\isactrlsub s\isactrlsub t\isactrlsub a\isactrlsub t\isactrlsub e\isanewline}%
\SNIP{definition:dotBrakeComponent-----------5}{%
\ \ \ \ \ \ \ \ \ \ \ \ \ \ \ \ \ \ \ \ \ \ \ \ \ \ {\isacharparenleft}{\kern0pt}select\isactrlsub B\isactrlsub r\isactrlsub a\isactrlsub k\isactrlsub e\isactrlsub C\isactrlsub o\isactrlsub m\isactrlsub p\isactrlsub o\isactrlsub n\isactrlsub e\isactrlsub n\isactrlsub t{\isasymO}{\isasymE}{\isasymM}{\isacharunderscore}{\kern0pt}{\isasymN}{\isasymU}{\isasymM}{\isasymB}{\isasymE}{\isasymR}\ reconst\isactrlsub {\isasymT}\isactrlsub {\isacharunderscore}{\kern0pt}\isactrlsub b\isactrlsub a\isactrlsub s\isactrlsub e{\isacharparenright}{\kern0pt}{\isacharparenright}{\kern0pt}{\isachardoublequoteclose}}%
\SNIP{definition:dotBrakeComponent----------------0}{%
\setisabellecontext{Brake{\isacharunderscore}{\kern0pt}System}%
\isakeywordONE{definition}\isamarkupfalse%
\ dot\isactrlsub B\isactrlsub r\isactrlsub a\isactrlsub k\isactrlsub e\isactrlsub C\isactrlsub o\isactrlsub m\isactrlsub p\isactrlsub o\isactrlsub n\isactrlsub e\isactrlsub n\isactrlsub t{\isasymF}{\isasymI}{\isasymT}{\isasymT}{\isasymI}{\isasymN}{\isasymG}{\isasymP}{\isasymO}{\isasymS}{\isasymI}{\isasymT}{\isasymI}{\isasymO}{\isasymN}\ {\isacharcolon}{\kern0pt}{\isacharcolon}{\kern0pt}\isanewline}%
\SNIP{definition:dotBrakeComponent----------------1}{%
\ \ {\isachardoublequoteopen}BrakeComponent\ {\isasymRightarrow}\ String{\isachardoublequoteclose}\isanewline}%
\SNIP{definition:dotBrakeComponent----------------2}{%
\ \ \ \ \ \ \ \ \ \ \ \ \ \ {\isacharparenleft}{\kern0pt}{\isachardoublequoteopen}{\isacharparenleft}{\kern0pt}{\isadigit{1}}{\isacharparenleft}{\kern0pt}{\isacharunderscore}{\kern0pt}{\isacharparenright}{\kern0pt}{\isachardot}{\kern0pt}fittingPosition\isactrlsub B\isactrlsub r\isactrlsub a\isactrlsub k\isactrlsub e\isactrlsub C\isactrlsub o\isactrlsub m\isactrlsub p\isactrlsub o\isactrlsub n\isactrlsub e\isactrlsub n\isactrlsub t{\isacharparenright}{\kern0pt}{\isachardoublequoteclose}\ {\isadigit{5}}{\isadigit{0}}{\isacharparenright}{\kern0pt}\ \isakeywordTWO{where}\isanewline}%
\SNIP{definition:dotBrakeComponent----------------3}{%
\ \ {\isachardoublequoteopen}{\isacharparenleft}{\kern0pt}X{\isacharparenright}{\kern0pt}{\isachardot}{\kern0pt}fittingPosition\isactrlsub B\isactrlsub r\isactrlsub a\isactrlsub k\isactrlsub e\isactrlsub C\isactrlsub o\isactrlsub m\isactrlsub p\isactrlsub o\isactrlsub n\isactrlsub e\isactrlsub n\isactrlsub t\ {\isasymequiv}\ eval{\isacharunderscore}{\kern0pt}extract\ X\isanewline}%
\SNIP{definition:dotBrakeComponent----------------4}{%
\ \ \ \ \ \ \ \ \ \ \ \ \ \ \ \ \ \ \ \ \ \ \ \ {\isacharparenleft}{\kern0pt}deref{\isacharunderscore}{\kern0pt}oid\isactrlsub B\isactrlsub r\isactrlsub a\isactrlsub k\isactrlsub e\isactrlsub C\isactrlsub o\isactrlsub m\isactrlsub p\isactrlsub o\isactrlsub n\isactrlsub e\isactrlsub n\isactrlsub t\ post\isactrlsub s\isactrlsub t\isactrlsub a\isactrlsub t\isactrlsub e\isanewline}%
\SNIP{definition:dotBrakeComponent----------------5}{%
\ \ \ \ \ \ \ \ \ \ \ \ \ \ \ \ \ \ \ \ \ \ \ \ \ \ {\isacharparenleft}{\kern0pt}select\isactrlsub B\isactrlsub r\isactrlsub a\isactrlsub k\isactrlsub e\isactrlsub C\isactrlsub o\isactrlsub m\isactrlsub p\isactrlsub o\isactrlsub n\isactrlsub e\isactrlsub n\isactrlsub t{\isasymF}{\isasymI}{\isasymT}{\isasymT}{\isasymI}{\isasymN}{\isasymG}{\isasymP}{\isasymO}{\isasymS}{\isasymI}{\isasymT}{\isasymI}{\isasymO}{\isasymN}\ reconst\isactrlsub {\isasymT}\isactrlsub {\isacharunderscore}{\kern0pt}\isactrlsub b\isactrlsub a\isactrlsub s\isactrlsub e{\isacharparenright}{\kern0pt}{\isacharparenright}{\kern0pt}{\isachardoublequoteclose}}%
\SNIP{definition:dotBrakeComponent---0}{%
\setisabellecontext{Brake{\isacharunderscore}{\kern0pt}System}%
\isakeywordONE{definition}\isamarkupfalse%
\ dot\isactrlsub B\isactrlsub r\isactrlsub a\isactrlsub k\isactrlsub e\isactrlsub C\isactrlsub o\isactrlsub m\isactrlsub p\isactrlsub o\isactrlsub n\isactrlsub e\isactrlsub n\isactrlsub t{\isasymI}{\isasymD}\ {\isacharcolon}{\kern0pt}{\isacharcolon}{\kern0pt}\ {\isachardoublequoteopen}BrakeComponent\ {\isasymRightarrow}\ String{\isachardoublequoteclose}\isanewline}%
\SNIP{definition:dotBrakeComponent---1}{%
\ \ \ \ \ \ \ \ \ \ \ \ \ \ {\isacharparenleft}{\kern0pt}{\isachardoublequoteopen}{\isacharparenleft}{\kern0pt}{\isadigit{1}}{\isacharparenleft}{\kern0pt}{\isacharunderscore}{\kern0pt}{\isacharparenright}{\kern0pt}{\isachardot}{\kern0pt}id\isactrlsub B\isactrlsub r\isactrlsub a\isactrlsub k\isactrlsub e\isactrlsub C\isactrlsub o\isactrlsub m\isactrlsub p\isactrlsub o\isactrlsub n\isactrlsub e\isactrlsub n\isactrlsub t{\isacharparenright}{\kern0pt}{\isachardoublequoteclose}\ {\isadigit{5}}{\isadigit{0}}{\isacharparenright}{\kern0pt}\ \isakeywordTWO{where}\isanewline}%
\SNIP{definition:dotBrakeComponent---2}{%
\ \ {\isachardoublequoteopen}{\isacharparenleft}{\kern0pt}X{\isacharparenright}{\kern0pt}{\isachardot}{\kern0pt}id\isactrlsub B\isactrlsub r\isactrlsub a\isactrlsub k\isactrlsub e\isactrlsub C\isactrlsub o\isactrlsub m\isactrlsub p\isactrlsub o\isactrlsub n\isactrlsub e\isactrlsub n\isactrlsub t\ {\isasymequiv}\ eval{\isacharunderscore}{\kern0pt}extract\ X\isanewline}%
\SNIP{definition:dotBrakeComponent---3}{%
\ \ \ \ \ \ \ \ \ \ \ \ \ \ \ \ \ \ \ \ \ \ \ \ {\isacharparenleft}{\kern0pt}deref{\isacharunderscore}{\kern0pt}oid\isactrlsub B\isactrlsub r\isactrlsub a\isactrlsub k\isactrlsub e\isactrlsub C\isactrlsub o\isactrlsub m\isactrlsub p\isactrlsub o\isactrlsub n\isactrlsub e\isactrlsub n\isactrlsub t\ post\isactrlsub s\isactrlsub t\isactrlsub a\isactrlsub t\isactrlsub e\isanewline}%
\SNIP{definition:dotBrakeComponent---4}{%
\ \ \ \ \ \ \ \ \ \ \ \ \ \ \ \ \ \ \ \ \ \ \ \ \ \ {\isacharparenleft}{\kern0pt}select\isactrlsub B\isactrlsub r\isactrlsub a\isactrlsub k\isactrlsub e\isactrlsub C\isactrlsub o\isactrlsub m\isactrlsub p\isactrlsub o\isactrlsub n\isactrlsub e\isactrlsub n\isactrlsub t{\isasymI}{\isasymD}\ reconst\isactrlsub {\isasymT}\isactrlsub {\isacharunderscore}{\kern0pt}\isactrlsub b\isactrlsub a\isactrlsub s\isactrlsub e{\isacharparenright}{\kern0pt}{\isacharparenright}{\kern0pt}{\isachardoublequoteclose}}%
\SNIP{definition:dotBrakeComponent------------------at-pre-0}{%
\setisabellecontext{Brake{\isacharunderscore}{\kern0pt}System}%
\isakeywordONE{definition}\isamarkupfalse%
\ dot\isactrlsub B\isactrlsub r\isactrlsub a\isactrlsub k\isactrlsub e\isactrlsub C\isactrlsub o\isactrlsub m\isactrlsub p\isactrlsub o\isactrlsub n\isactrlsub e\isactrlsub n\isactrlsub t{\isasymS}{\isasymP}{\isasymE}{\isasymC}{\isasymI}{\isasymF}{\isasymI}{\isasymC}{\isasymA}{\isasymT}{\isasymI}{\isasymO}{\isasymN}{\isasymT}{\isasymY}{\isasymP}{\isasymE}{\isacharunderscore}{\kern0pt}at{\isacharunderscore}{\kern0pt}pre\ {\isacharcolon}{\kern0pt}{\isacharcolon}{\kern0pt}\isanewline}%
\SNIP{definition:dotBrakeComponent------------------at-pre-1}{%
\ \ {\isachardoublequoteopen}BrakeComponent\ {\isasymRightarrow}\ String{\isachardoublequoteclose}\isanewline}%
\SNIP{definition:dotBrakeComponent------------------at-pre-2}{%
\ \ \ \ \ \ \ \ \ \ \ \ \ \ {\isacharparenleft}{\kern0pt}{\isachardoublequoteopen}{\isacharparenleft}{\kern0pt}{\isadigit{1}}{\isacharparenleft}{\kern0pt}{\isacharunderscore}{\kern0pt}{\isacharparenright}{\kern0pt}{\isachardot}{\kern0pt}specificationType\isactrlsub B\isactrlsub r\isactrlsub a\isactrlsub k\isactrlsub e\isactrlsub C\isactrlsub o\isactrlsub m\isactrlsub p\isactrlsub o\isactrlsub n\isactrlsub e\isactrlsub n\isactrlsub t{\isacharat}{\kern0pt}pre{\isacharparenright}{\kern0pt}{\isachardoublequoteclose}\ {\isadigit{5}}{\isadigit{0}}{\isacharparenright}{\kern0pt}\ \isakeywordTWO{where}\isanewline}%
\SNIP{definition:dotBrakeComponent------------------at-pre-3}{%
\ \ {\isachardoublequoteopen}{\isacharparenleft}{\kern0pt}X{\isacharparenright}{\kern0pt}{\isachardot}{\kern0pt}specificationType\isactrlsub B\isactrlsub r\isactrlsub a\isactrlsub k\isactrlsub e\isactrlsub C\isactrlsub o\isactrlsub m\isactrlsub p\isactrlsub o\isactrlsub n\isactrlsub e\isactrlsub n\isactrlsub t{\isacharat}{\kern0pt}pre\ {\isacharequal}{\kern0pt}\ eval{\isacharunderscore}{\kern0pt}extract\ X\isanewline}%
\SNIP{definition:dotBrakeComponent------------------at-pre-4}{%
\ \ \ \ \ \ \ \ \ \ \ \ \ \ \ \ \ \ \ \ \ \ \ \ {\isacharparenleft}{\kern0pt}deref{\isacharunderscore}{\kern0pt}oid\isactrlsub B\isactrlsub r\isactrlsub a\isactrlsub k\isactrlsub e\isactrlsub C\isactrlsub o\isactrlsub m\isactrlsub p\isactrlsub o\isactrlsub n\isactrlsub e\isactrlsub n\isactrlsub t\ pre\isactrlsub s\isactrlsub t\isactrlsub a\isactrlsub t\isactrlsub e\isanewline}%
\SNIP{definition:dotBrakeComponent------------------at-pre-5}{%
\ \ \ \ \ \ \ \ \ \ \ \ \ \ \ \ \ \ \ \ \ \ \ \ \ \ {\isacharparenleft}{\kern0pt}select\isactrlsub B\isactrlsub r\isactrlsub a\isactrlsub k\isactrlsub e\isactrlsub C\isactrlsub o\isactrlsub m\isactrlsub p\isactrlsub o\isactrlsub n\isactrlsub e\isactrlsub n\isactrlsub t{\isasymS}{\isasymP}{\isasymE}{\isasymC}{\isasymI}{\isasymF}{\isasymI}{\isasymC}{\isasymA}{\isasymT}{\isasymI}{\isasymO}{\isasymN}{\isasymT}{\isasymY}{\isasymP}{\isasymE}\ reconst\isactrlsub {\isasymT}\isactrlsub {\isacharunderscore}{\kern0pt}\isactrlsub b\isactrlsub a\isactrlsub s\isactrlsub e{\isacharparenright}{\kern0pt}{\isacharparenright}{\kern0pt}{\isachardoublequoteclose}}%
\SNIP{definition:dotBrakeComponent-----------at-pre-0}{%
\setisabellecontext{Brake{\isacharunderscore}{\kern0pt}System}%
\isakeywordONE{definition}\isamarkupfalse%
\ dot\isactrlsub B\isactrlsub r\isactrlsub a\isactrlsub k\isactrlsub e\isactrlsub C\isactrlsub o\isactrlsub m\isactrlsub p\isactrlsub o\isactrlsub n\isactrlsub e\isactrlsub n\isactrlsub t{\isasymO}{\isasymE}{\isasymM}{\isacharunderscore}{\kern0pt}{\isasymN}{\isasymU}{\isasymM}{\isasymB}{\isasymE}{\isasymR}{\isacharunderscore}{\kern0pt}at{\isacharunderscore}{\kern0pt}pre\ {\isacharcolon}{\kern0pt}{\isacharcolon}{\kern0pt}\isanewline}%
\SNIP{definition:dotBrakeComponent-----------at-pre-1}{%
\ \ {\isachardoublequoteopen}BrakeComponent\ {\isasymRightarrow}\ Integer{\isachardoublequoteclose}\isanewline}%
\SNIP{definition:dotBrakeComponent-----------at-pre-2}{%
\ \ \ \ \ \ \ \ \ \ \ \ \ \ {\isacharparenleft}{\kern0pt}{\isachardoublequoteopen}{\isacharparenleft}{\kern0pt}{\isadigit{1}}{\isacharparenleft}{\kern0pt}{\isacharunderscore}{\kern0pt}{\isacharparenright}{\kern0pt}{\isachardot}{\kern0pt}OEM{\isacharprime}{\kern0pt}{\isacharunderscore}{\kern0pt}number\isactrlsub B\isactrlsub r\isactrlsub a\isactrlsub k\isactrlsub e\isactrlsub C\isactrlsub o\isactrlsub m\isactrlsub p\isactrlsub o\isactrlsub n\isactrlsub e\isactrlsub n\isactrlsub t{\isacharat}{\kern0pt}pre{\isacharparenright}{\kern0pt}{\isachardoublequoteclose}\ {\isadigit{5}}{\isadigit{0}}{\isacharparenright}{\kern0pt}\ \isakeywordTWO{where}\isanewline}%
\SNIP{definition:dotBrakeComponent-----------at-pre-3}{%
\ \ {\isachardoublequoteopen}{\isacharparenleft}{\kern0pt}X{\isacharparenright}{\kern0pt}{\isachardot}{\kern0pt}OEM{\isacharunderscore}{\kern0pt}number\isactrlsub B\isactrlsub r\isactrlsub a\isactrlsub k\isactrlsub e\isactrlsub C\isactrlsub o\isactrlsub m\isactrlsub p\isactrlsub o\isactrlsub n\isactrlsub e\isactrlsub n\isactrlsub t{\isacharat}{\kern0pt}pre\ {\isasymequiv}\ eval{\isacharunderscore}{\kern0pt}extract\ X\isanewline}%
\SNIP{definition:dotBrakeComponent-----------at-pre-4}{%
\ \ \ \ \ \ \ \ \ \ \ \ \ \ \ \ \ \ \ \ \ \ \ \ {\isacharparenleft}{\kern0pt}deref{\isacharunderscore}{\kern0pt}oid\isactrlsub B\isactrlsub r\isactrlsub a\isactrlsub k\isactrlsub e\isactrlsub C\isactrlsub o\isactrlsub m\isactrlsub p\isactrlsub o\isactrlsub n\isactrlsub e\isactrlsub n\isactrlsub t\ pre\isactrlsub s\isactrlsub t\isactrlsub a\isactrlsub t\isactrlsub e\isanewline}%
\SNIP{definition:dotBrakeComponent-----------at-pre-5}{%
\ \ \ \ \ \ \ \ \ \ \ \ \ \ \ \ \ \ \ \ \ \ \ \ \ \ {\isacharparenleft}{\kern0pt}select\isactrlsub B\isactrlsub r\isactrlsub a\isactrlsub k\isactrlsub e\isactrlsub C\isactrlsub o\isactrlsub m\isactrlsub p\isactrlsub o\isactrlsub n\isactrlsub e\isactrlsub n\isactrlsub t{\isasymO}{\isasymE}{\isasymM}{\isacharunderscore}{\kern0pt}{\isasymN}{\isasymU}{\isasymM}{\isasymB}{\isasymE}{\isasymR}\ reconst\isactrlsub {\isasymT}\isactrlsub {\isacharunderscore}{\kern0pt}\isactrlsub b\isactrlsub a\isactrlsub s\isactrlsub e{\isacharparenright}{\kern0pt}{\isacharparenright}{\kern0pt}{\isachardoublequoteclose}}%
\SNIP{definition:dotBrakeComponent----------------at-pre-0}{%
\setisabellecontext{Brake{\isacharunderscore}{\kern0pt}System}%
\isakeywordONE{definition}\isamarkupfalse%
\ dot\isactrlsub B\isactrlsub r\isactrlsub a\isactrlsub k\isactrlsub e\isactrlsub C\isactrlsub o\isactrlsub m\isactrlsub p\isactrlsub o\isactrlsub n\isactrlsub e\isactrlsub n\isactrlsub t{\isasymF}{\isasymI}{\isasymT}{\isasymT}{\isasymI}{\isasymN}{\isasymG}{\isasymP}{\isasymO}{\isasymS}{\isasymI}{\isasymT}{\isasymI}{\isasymO}{\isasymN}{\isacharunderscore}{\kern0pt}at{\isacharunderscore}{\kern0pt}pre\ {\isacharcolon}{\kern0pt}{\isacharcolon}{\kern0pt}\isanewline}%
\SNIP{definition:dotBrakeComponent----------------at-pre-1}{%
\ \ {\isachardoublequoteopen}BrakeComponent\ {\isasymRightarrow}\ String{\isachardoublequoteclose}\isanewline}%
\SNIP{definition:dotBrakeComponent----------------at-pre-2}{%
\ \ \ \ \ \ \ \ \ \ \ \ \ \ {\isacharparenleft}{\kern0pt}{\isachardoublequoteopen}{\isacharparenleft}{\kern0pt}{\isadigit{1}}{\isacharparenleft}{\kern0pt}{\isacharunderscore}{\kern0pt}{\isacharparenright}{\kern0pt}{\isachardot}{\kern0pt}fittingPosition\isactrlsub B\isactrlsub r\isactrlsub a\isactrlsub k\isactrlsub e\isactrlsub C\isactrlsub o\isactrlsub m\isactrlsub p\isactrlsub o\isactrlsub n\isactrlsub e\isactrlsub n\isactrlsub t{\isacharat}{\kern0pt}pre{\isacharparenright}{\kern0pt}{\isachardoublequoteclose}\ {\isadigit{5}}{\isadigit{0}}{\isacharparenright}{\kern0pt}\ \isakeywordTWO{where}\isanewline}%
\SNIP{definition:dotBrakeComponent----------------at-pre-3}{%
\ \ {\isachardoublequoteopen}{\isacharparenleft}{\kern0pt}X{\isacharparenright}{\kern0pt}{\isachardot}{\kern0pt}fittingPosition\isactrlsub B\isactrlsub r\isactrlsub a\isactrlsub k\isactrlsub e\isactrlsub C\isactrlsub o\isactrlsub m\isactrlsub p\isactrlsub o\isactrlsub n\isactrlsub e\isactrlsub n\isactrlsub t{\isacharat}{\kern0pt}pre\ {\isasymequiv}\ eval{\isacharunderscore}{\kern0pt}extract\ X\isanewline}%
\SNIP{definition:dotBrakeComponent----------------at-pre-4}{%
\ \ \ \ \ \ \ \ \ \ \ \ \ \ \ \ \ \ \ \ \ \ \ \ {\isacharparenleft}{\kern0pt}deref{\isacharunderscore}{\kern0pt}oid\isactrlsub B\isactrlsub r\isactrlsub a\isactrlsub k\isactrlsub e\isactrlsub C\isactrlsub o\isactrlsub m\isactrlsub p\isactrlsub o\isactrlsub n\isactrlsub e\isactrlsub n\isactrlsub t\ pre\isactrlsub s\isactrlsub t\isactrlsub a\isactrlsub t\isactrlsub e\isanewline}%
\SNIP{definition:dotBrakeComponent----------------at-pre-5}{%
\ \ \ \ \ \ \ \ \ \ \ \ \ \ \ \ \ \ \ \ \ \ \ \ \ \ {\isacharparenleft}{\kern0pt}select\isactrlsub B\isactrlsub r\isactrlsub a\isactrlsub k\isactrlsub e\isactrlsub C\isactrlsub o\isactrlsub m\isactrlsub p\isactrlsub o\isactrlsub n\isactrlsub e\isactrlsub n\isactrlsub t{\isasymF}{\isasymI}{\isasymT}{\isasymT}{\isasymI}{\isasymN}{\isasymG}{\isasymP}{\isasymO}{\isasymS}{\isasymI}{\isasymT}{\isasymI}{\isasymO}{\isasymN}\ reconst\isactrlsub {\isasymT}\isactrlsub {\isacharunderscore}{\kern0pt}\isactrlsub b\isactrlsub a\isactrlsub s\isactrlsub e{\isacharparenright}{\kern0pt}{\isacharparenright}{\kern0pt}{\isachardoublequoteclose}}%
\SNIP{definition:dotBrakeComponent---at-pre-0}{%
\setisabellecontext{Brake{\isacharunderscore}{\kern0pt}System}%
\isakeywordONE{definition}\isamarkupfalse%
\ dot\isactrlsub B\isactrlsub r\isactrlsub a\isactrlsub k\isactrlsub e\isactrlsub C\isactrlsub o\isactrlsub m\isactrlsub p\isactrlsub o\isactrlsub n\isactrlsub e\isactrlsub n\isactrlsub t{\isasymI}{\isasymD}{\isacharunderscore}{\kern0pt}at{\isacharunderscore}{\kern0pt}pre\ {\isacharcolon}{\kern0pt}{\isacharcolon}{\kern0pt}\ {\isachardoublequoteopen}BrakeComponent\ {\isasymRightarrow}\ String{\isachardoublequoteclose}\isanewline}%
\SNIP{definition:dotBrakeComponent---at-pre-1}{%
\ \ \ \ \ \ \ \ \ \ \ \ \ \ {\isacharparenleft}{\kern0pt}{\isachardoublequoteopen}{\isacharparenleft}{\kern0pt}{\isadigit{1}}{\isacharparenleft}{\kern0pt}{\isacharunderscore}{\kern0pt}{\isacharparenright}{\kern0pt}{\isachardot}{\kern0pt}id\isactrlsub B\isactrlsub r\isactrlsub a\isactrlsub k\isactrlsub e\isactrlsub C\isactrlsub o\isactrlsub m\isactrlsub p\isactrlsub o\isactrlsub n\isactrlsub e\isactrlsub n\isactrlsub t{\isacharat}{\kern0pt}pre{\isacharparenright}{\kern0pt}{\isachardoublequoteclose}\ {\isadigit{5}}{\isadigit{0}}{\isacharparenright}{\kern0pt}\ \isakeywordTWO{where}\isanewline}%
\SNIP{definition:dotBrakeComponent---at-pre-2}{%
\ \ {\isachardoublequoteopen}{\isacharparenleft}{\kern0pt}X{\isacharparenright}{\kern0pt}{\isachardot}{\kern0pt}id\isactrlsub B\isactrlsub r\isactrlsub a\isactrlsub k\isactrlsub e\isactrlsub C\isactrlsub o\isactrlsub m\isactrlsub p\isactrlsub o\isactrlsub n\isactrlsub e\isactrlsub n\isactrlsub t{\isacharat}{\kern0pt}pre\ {\isasymequiv}\ eval{\isacharunderscore}{\kern0pt}extract\ X\isanewline}%
\SNIP{definition:dotBrakeComponent---at-pre-3}{%
\ \ \ \ \ \ \ \ \ \ \ \ \ \ \ \ \ \ \ \ \ \ \ \ {\isacharparenleft}{\kern0pt}deref{\isacharunderscore}{\kern0pt}oid\isactrlsub B\isactrlsub r\isactrlsub a\isactrlsub k\isactrlsub e\isactrlsub C\isactrlsub o\isactrlsub m\isactrlsub p\isactrlsub o\isactrlsub n\isactrlsub e\isactrlsub n\isactrlsub t\ pre\isactrlsub s\isactrlsub t\isactrlsub a\isactrlsub t\isactrlsub e\isanewline}%
\SNIP{definition:dotBrakeComponent---at-pre-4}{%
\ \ \ \ \ \ \ \ \ \ \ \ \ \ \ \ \ \ \ \ \ \ \ \ \ \ {\isacharparenleft}{\kern0pt}select\isactrlsub B\isactrlsub r\isactrlsub a\isactrlsub k\isactrlsub e\isactrlsub C\isactrlsub o\isactrlsub m\isactrlsub p\isactrlsub o\isactrlsub n\isactrlsub e\isactrlsub n\isactrlsub t{\isasymI}{\isasymD}\ reconst\isactrlsub {\isasymT}\isactrlsub {\isacharunderscore}{\kern0pt}\isactrlsub b\isactrlsub a\isactrlsub s\isactrlsub e{\isacharparenright}{\kern0pt}{\isacharparenright}{\kern0pt}{\isachardoublequoteclose}}%
\SNIP{definition:dotABSSensor------------------0}{%
\setisabellecontext{Brake{\isacharunderscore}{\kern0pt}System}%
\isakeywordONE{definition}\isamarkupfalse%
\ dot\isactrlsub A\isactrlsub B\isactrlsub S\isactrlsub S\isactrlsub e\isactrlsub n\isactrlsub s\isactrlsub o\isactrlsub r{\isasymS}{\isasymP}{\isasymE}{\isasymC}{\isasymI}{\isasymF}{\isasymI}{\isasymC}{\isasymA}{\isasymT}{\isasymI}{\isasymO}{\isasymN}{\isasymT}{\isasymY}{\isasymP}{\isasymE}\ {\isacharcolon}{\kern0pt}{\isacharcolon}{\kern0pt}\isanewline}%
\SNIP{definition:dotABSSensor------------------1}{%
\ \ {\isachardoublequoteopen}ABSSensor\ {\isasymRightarrow}\ String{\isachardoublequoteclose}\isanewline}%
\SNIP{definition:dotABSSensor------------------2}{%
\ \ \ \ \ \ \ \ \ \ \ \ \ \ {\isacharparenleft}{\kern0pt}{\isachardoublequoteopen}{\isacharparenleft}{\kern0pt}{\isadigit{1}}{\isacharparenleft}{\kern0pt}{\isacharunderscore}{\kern0pt}{\isacharparenright}{\kern0pt}{\isachardot}{\kern0pt}specificationType\isactrlsub A\isactrlsub B\isactrlsub S\isactrlsub S\isactrlsub e\isactrlsub n\isactrlsub s\isactrlsub o\isactrlsub r{\isacharparenright}{\kern0pt}{\isachardoublequoteclose}\ {\isadigit{5}}{\isadigit{0}}{\isacharparenright}{\kern0pt}\ \isakeywordTWO{where}\isanewline}%
\SNIP{definition:dotABSSensor------------------3}{%
\ \ {\isachardoublequoteopen}{\isacharparenleft}{\kern0pt}X{\isacharparenright}{\kern0pt}{\isachardot}{\kern0pt}specificationType\isactrlsub A\isactrlsub B\isactrlsub S\isactrlsub S\isactrlsub e\isactrlsub n\isactrlsub s\isactrlsub o\isactrlsub r\ {\isasymequiv}\ eval{\isacharunderscore}{\kern0pt}extract\ X\isanewline}%
\SNIP{definition:dotABSSensor------------------4}{%
\ \ \ \ \ \ \ \ \ \ \ \ \ \ \ \ \ \ \ \ \ \ \ \ {\isacharparenleft}{\kern0pt}deref{\isacharunderscore}{\kern0pt}oid\isactrlsub A\isactrlsub B\isactrlsub S\isactrlsub S\isactrlsub e\isactrlsub n\isactrlsub s\isactrlsub o\isactrlsub r\ post\isactrlsub s\isactrlsub t\isactrlsub a\isactrlsub t\isactrlsub e\isanewline}%
\SNIP{definition:dotABSSensor------------------5}{%
\ \ \ \ \ \ \ \ \ \ \ \ \ \ \ \ \ \ \ \ \ \ \ \ \ \ {\isacharparenleft}{\kern0pt}select\isactrlsub A\isactrlsub B\isactrlsub S\isactrlsub S\isactrlsub e\isactrlsub n\isactrlsub s\isactrlsub o\isactrlsub r{\isasymS}{\isasymP}{\isasymE}{\isasymC}{\isasymI}{\isasymF}{\isasymI}{\isasymC}{\isasymA}{\isasymT}{\isasymI}{\isasymO}{\isasymN}{\isasymT}{\isasymY}{\isasymP}{\isasymE}\ reconst\isactrlsub {\isasymT}\isactrlsub {\isacharunderscore}{\kern0pt}\isactrlsub b\isactrlsub a\isactrlsub s\isactrlsub e{\isacharparenright}{\kern0pt}{\isacharparenright}{\kern0pt}{\isachardoublequoteclose}}%
\SNIP{definition:dotABSSensor-----------0}{%
\setisabellecontext{Brake{\isacharunderscore}{\kern0pt}System}%
\isakeywordONE{definition}\isamarkupfalse%
\ dot\isactrlsub A\isactrlsub B\isactrlsub S\isactrlsub S\isactrlsub e\isactrlsub n\isactrlsub s\isactrlsub o\isactrlsub r{\isasymO}{\isasymE}{\isasymM}{\isacharunderscore}{\kern0pt}{\isasymN}{\isasymU}{\isasymM}{\isasymB}{\isasymE}{\isasymR}\ {\isacharcolon}{\kern0pt}{\isacharcolon}{\kern0pt}\isanewline}%
\SNIP{definition:dotABSSensor-----------1}{%
\ \ {\isachardoublequoteopen}ABSSensor\ {\isasymRightarrow}\ Integer{\isachardoublequoteclose}\isanewline}%
\SNIP{definition:dotABSSensor-----------2}{%
\ \ \ \ \ \ \ \ \ \ \ \ \ \ {\isacharparenleft}{\kern0pt}{\isachardoublequoteopen}{\isacharparenleft}{\kern0pt}{\isadigit{1}}{\isacharparenleft}{\kern0pt}{\isacharunderscore}{\kern0pt}{\isacharparenright}{\kern0pt}{\isachardot}{\kern0pt}OEM{\isacharprime}{\kern0pt}{\isacharunderscore}{\kern0pt}number\isactrlsub A\isactrlsub B\isactrlsub S\isactrlsub S\isactrlsub e\isactrlsub n\isactrlsub s\isactrlsub o\isactrlsub r{\isacharparenright}{\kern0pt}{\isachardoublequoteclose}\ {\isadigit{5}}{\isadigit{0}}{\isacharparenright}{\kern0pt}\ \isakeywordTWO{where}\isanewline}%
\SNIP{definition:dotABSSensor-----------3}{%
\ \ {\isachardoublequoteopen}{\isacharparenleft}{\kern0pt}X{\isacharparenright}{\kern0pt}{\isachardot}{\kern0pt}OEM{\isacharunderscore}{\kern0pt}number\isactrlsub A\isactrlsub B\isactrlsub S\isactrlsub S\isactrlsub e\isactrlsub n\isactrlsub s\isactrlsub o\isactrlsub r\ {\isasymequiv}\ eval{\isacharunderscore}{\kern0pt}extract\ X\isanewline}%
\SNIP{definition:dotABSSensor-----------4}{%
\ \ \ \ \ \ \ \ \ \ \ \ \ \ \ \ \ \ \ \ \ \ \ \ {\isacharparenleft}{\kern0pt}deref{\isacharunderscore}{\kern0pt}oid\isactrlsub A\isactrlsub B\isactrlsub S\isactrlsub S\isactrlsub e\isactrlsub n\isactrlsub s\isactrlsub o\isactrlsub r\ post\isactrlsub s\isactrlsub t\isactrlsub a\isactrlsub t\isactrlsub e\isanewline}%
\SNIP{definition:dotABSSensor-----------5}{%
\ \ \ \ \ \ \ \ \ \ \ \ \ \ \ \ \ \ \ \ \ \ \ \ \ \ {\isacharparenleft}{\kern0pt}select\isactrlsub A\isactrlsub B\isactrlsub S\isactrlsub S\isactrlsub e\isactrlsub n\isactrlsub s\isactrlsub o\isactrlsub r{\isasymO}{\isasymE}{\isasymM}{\isacharunderscore}{\kern0pt}{\isasymN}{\isasymU}{\isasymM}{\isasymB}{\isasymE}{\isasymR}\ reconst\isactrlsub {\isasymT}\isactrlsub {\isacharunderscore}{\kern0pt}\isactrlsub b\isactrlsub a\isactrlsub s\isactrlsub e{\isacharparenright}{\kern0pt}{\isacharparenright}{\kern0pt}{\isachardoublequoteclose}}%
\SNIP{definition:dotABSSensor----------------0}{%
\setisabellecontext{Brake{\isacharunderscore}{\kern0pt}System}%
\isakeywordONE{definition}\isamarkupfalse%
\ dot\isactrlsub A\isactrlsub B\isactrlsub S\isactrlsub S\isactrlsub e\isactrlsub n\isactrlsub s\isactrlsub o\isactrlsub r{\isasymF}{\isasymI}{\isasymT}{\isasymT}{\isasymI}{\isasymN}{\isasymG}{\isasymP}{\isasymO}{\isasymS}{\isasymI}{\isasymT}{\isasymI}{\isasymO}{\isasymN}\ {\isacharcolon}{\kern0pt}{\isacharcolon}{\kern0pt}\isanewline}%
\SNIP{definition:dotABSSensor----------------1}{%
\ \ {\isachardoublequoteopen}ABSSensor\ {\isasymRightarrow}\ String{\isachardoublequoteclose}\isanewline}%
\SNIP{definition:dotABSSensor----------------2}{%
\ \ \ \ \ \ \ \ \ \ \ \ \ \ {\isacharparenleft}{\kern0pt}{\isachardoublequoteopen}{\isacharparenleft}{\kern0pt}{\isadigit{1}}{\isacharparenleft}{\kern0pt}{\isacharunderscore}{\kern0pt}{\isacharparenright}{\kern0pt}{\isachardot}{\kern0pt}fittingPosition\isactrlsub A\isactrlsub B\isactrlsub S\isactrlsub S\isactrlsub e\isactrlsub n\isactrlsub s\isactrlsub o\isactrlsub r{\isacharparenright}{\kern0pt}{\isachardoublequoteclose}\ {\isadigit{5}}{\isadigit{0}}{\isacharparenright}{\kern0pt}\ \isakeywordTWO{where}\isanewline}%
\SNIP{definition:dotABSSensor----------------3}{%
\ \ {\isachardoublequoteopen}{\isacharparenleft}{\kern0pt}X{\isacharparenright}{\kern0pt}{\isachardot}{\kern0pt}fittingPosition\isactrlsub A\isactrlsub B\isactrlsub S\isactrlsub S\isactrlsub e\isactrlsub n\isactrlsub s\isactrlsub o\isactrlsub r\ {\isasymequiv}\ eval{\isacharunderscore}{\kern0pt}extract\ X\isanewline}%
\SNIP{definition:dotABSSensor----------------4}{%
\ \ \ \ \ \ \ \ \ \ \ \ \ \ \ \ \ \ \ \ \ \ \ \ {\isacharparenleft}{\kern0pt}deref{\isacharunderscore}{\kern0pt}oid\isactrlsub A\isactrlsub B\isactrlsub S\isactrlsub S\isactrlsub e\isactrlsub n\isactrlsub s\isactrlsub o\isactrlsub r\ post\isactrlsub s\isactrlsub t\isactrlsub a\isactrlsub t\isactrlsub e\isanewline}%
\SNIP{definition:dotABSSensor----------------5}{%
\ \ \ \ \ \ \ \ \ \ \ \ \ \ \ \ \ \ \ \ \ \ \ \ \ \ {\isacharparenleft}{\kern0pt}select\isactrlsub A\isactrlsub B\isactrlsub S\isactrlsub S\isactrlsub e\isactrlsub n\isactrlsub s\isactrlsub o\isactrlsub r{\isasymF}{\isasymI}{\isasymT}{\isasymT}{\isasymI}{\isasymN}{\isasymG}{\isasymP}{\isasymO}{\isasymS}{\isasymI}{\isasymT}{\isasymI}{\isasymO}{\isasymN}\ reconst\isactrlsub {\isasymT}\isactrlsub {\isacharunderscore}{\kern0pt}\isactrlsub b\isactrlsub a\isactrlsub s\isactrlsub e{\isacharparenright}{\kern0pt}{\isacharparenright}{\kern0pt}{\isachardoublequoteclose}}%
\SNIP{definition:dotABSSensor---0}{%
\setisabellecontext{Brake{\isacharunderscore}{\kern0pt}System}%
\isakeywordONE{definition}\isamarkupfalse%
\ dot\isactrlsub A\isactrlsub B\isactrlsub S\isactrlsub S\isactrlsub e\isactrlsub n\isactrlsub s\isactrlsub o\isactrlsub r{\isasymI}{\isasymD}\ {\isacharcolon}{\kern0pt}{\isacharcolon}{\kern0pt}\ {\isachardoublequoteopen}ABSSensor\ {\isasymRightarrow}\ String{\isachardoublequoteclose}\isanewline}%
\SNIP{definition:dotABSSensor---1}{%
\ \ \ \ \ \ \ \ \ \ \ \ \ \ {\isacharparenleft}{\kern0pt}{\isachardoublequoteopen}{\isacharparenleft}{\kern0pt}{\isadigit{1}}{\isacharparenleft}{\kern0pt}{\isacharunderscore}{\kern0pt}{\isacharparenright}{\kern0pt}{\isachardot}{\kern0pt}id\isactrlsub A\isactrlsub B\isactrlsub S\isactrlsub S\isactrlsub e\isactrlsub n\isactrlsub s\isactrlsub o\isactrlsub r{\isacharparenright}{\kern0pt}{\isachardoublequoteclose}\ {\isadigit{5}}{\isadigit{0}}{\isacharparenright}{\kern0pt}\ \isakeywordTWO{where}\isanewline}%
\SNIP{definition:dotABSSensor---2}{%
\ \ {\isachardoublequoteopen}{\isacharparenleft}{\kern0pt}X{\isacharparenright}{\kern0pt}{\isachardot}{\kern0pt}id\isactrlsub A\isactrlsub B\isactrlsub S\isactrlsub S\isactrlsub e\isactrlsub n\isactrlsub s\isactrlsub o\isactrlsub r\ {\isasymequiv}\ eval{\isacharunderscore}{\kern0pt}extract\ X\isanewline}%
\SNIP{definition:dotABSSensor---3}{%
\ \ \ \ \ \ \ \ \ \ \ \ \ \ \ \ \ \ \ \ \ \ \ \ {\isacharparenleft}{\kern0pt}deref{\isacharunderscore}{\kern0pt}oid\isactrlsub A\isactrlsub B\isactrlsub S\isactrlsub S\isactrlsub e\isactrlsub n\isactrlsub s\isactrlsub o\isactrlsub r\ post\isactrlsub s\isactrlsub t\isactrlsub a\isactrlsub t\isactrlsub e\isanewline}%
\SNIP{definition:dotABSSensor---4}{%
\ \ \ \ \ \ \ \ \ \ \ \ \ \ \ \ \ \ \ \ \ \ \ \ \ \ {\isacharparenleft}{\kern0pt}select\isactrlsub A\isactrlsub B\isactrlsub S\isactrlsub S\isactrlsub e\isactrlsub n\isactrlsub s\isactrlsub o\isactrlsub r{\isasymI}{\isasymD}\ reconst\isactrlsub {\isasymT}\isactrlsub {\isacharunderscore}{\kern0pt}\isactrlsub b\isactrlsub a\isactrlsub s\isactrlsub e{\isacharparenright}{\kern0pt}{\isacharparenright}{\kern0pt}{\isachardoublequoteclose}}%
\SNIP{definition:dotABSSensor-----------0}{%
\setisabellecontext{Brake{\isacharunderscore}{\kern0pt}System}%
\isakeywordONE{definition}\isamarkupfalse%
\ dot\isactrlsub A\isactrlsub B\isactrlsub S\isactrlsub S\isactrlsub e\isactrlsub n\isactrlsub s\isactrlsub o\isactrlsub r{\isasymS}{\isasymE}{\isasymN}{\isasymS}{\isasymO}{\isasymR}{\isasymT}{\isasymY}{\isasymP}{\isasymE}\ {\isacharcolon}{\kern0pt}{\isacharcolon}{\kern0pt}\isanewline}%
\SNIP{definition:dotABSSensor-----------1}{%
\ \ {\isachardoublequoteopen}ABSSensor\ {\isasymRightarrow}\ String{\isachardoublequoteclose}\isanewline}%
\SNIP{definition:dotABSSensor-----------2}{%
\ \ \ \ \ \ \ \ \ \ \ \ \ \ {\isacharparenleft}{\kern0pt}{\isachardoublequoteopen}{\isacharparenleft}{\kern0pt}{\isadigit{1}}{\isacharparenleft}{\kern0pt}{\isacharunderscore}{\kern0pt}{\isacharparenright}{\kern0pt}{\isachardot}{\kern0pt}sensorType\isactrlsub A\isactrlsub B\isactrlsub S\isactrlsub S\isactrlsub e\isactrlsub n\isactrlsub s\isactrlsub o\isactrlsub r{\isacharparenright}{\kern0pt}{\isachardoublequoteclose}\ {\isadigit{5}}{\isadigit{0}}{\isacharparenright}{\kern0pt}\ \isakeywordTWO{where}\isanewline}%
\SNIP{definition:dotABSSensor-----------3}{%
\ \ {\isachardoublequoteopen}{\isacharparenleft}{\kern0pt}X{\isacharparenright}{\kern0pt}{\isachardot}{\kern0pt}sensorType\isactrlsub A\isactrlsub B\isactrlsub S\isactrlsub S\isactrlsub e\isactrlsub n\isactrlsub s\isactrlsub o\isactrlsub r\ {\isasymequiv}\ eval{\isacharunderscore}{\kern0pt}extract\ X\isanewline}%
\SNIP{definition:dotABSSensor-----------4}{%
\ \ \ \ \ \ \ \ \ \ \ \ \ \ \ \ \ \ \ \ \ \ \ \ {\isacharparenleft}{\kern0pt}deref{\isacharunderscore}{\kern0pt}oid\isactrlsub A\isactrlsub B\isactrlsub S\isactrlsub S\isactrlsub e\isactrlsub n\isactrlsub s\isactrlsub o\isactrlsub r\ post\isactrlsub s\isactrlsub t\isactrlsub a\isactrlsub t\isactrlsub e\isanewline}%
\SNIP{definition:dotABSSensor-----------5}{%
\ \ \ \ \ \ \ \ \ \ \ \ \ \ \ \ \ \ \ \ \ \ \ \ \ \ {\isacharparenleft}{\kern0pt}select\isactrlsub A\isactrlsub B\isactrlsub S\isactrlsub S\isactrlsub e\isactrlsub n\isactrlsub s\isactrlsub o\isactrlsub r{\isasymS}{\isasymE}{\isasymN}{\isasymS}{\isasymO}{\isasymR}{\isasymT}{\isasymY}{\isasymP}{\isasymE}\ reconst\isactrlsub {\isasymT}\isactrlsub {\isacharunderscore}{\kern0pt}\isactrlsub b\isactrlsub a\isactrlsub s\isactrlsub e{\isacharparenright}{\kern0pt}{\isacharparenright}{\kern0pt}{\isachardoublequoteclose}}%
\SNIP{definition:dotABSSensor-------------0}{%
\setisabellecontext{Brake{\isacharunderscore}{\kern0pt}System}%
\isakeywordONE{definition}\isamarkupfalse%
\ dot\isactrlsub A\isactrlsub B\isactrlsub S\isactrlsub S\isactrlsub e\isactrlsub n\isactrlsub s\isactrlsub o\isactrlsub r{\isasymF}{\isasymI}{\isasymT}{\isasymT}{\isasymI}{\isasymN}{\isasymG}{\isasymD}{\isasymE}{\isasymP}{\isasymT}{\isasymH}\ {\isacharcolon}{\kern0pt}{\isacharcolon}{\kern0pt}\isanewline}%
\SNIP{definition:dotABSSensor-------------1}{%
\ \ {\isachardoublequoteopen}ABSSensor\ {\isasymRightarrow}\ Integer{\isachardoublequoteclose}\isanewline}%
\SNIP{definition:dotABSSensor-------------2}{%
\ \ \ \ \ \ \ \ \ \ \ \ \ \ {\isacharparenleft}{\kern0pt}{\isachardoublequoteopen}{\isacharparenleft}{\kern0pt}{\isadigit{1}}{\isacharparenleft}{\kern0pt}{\isacharunderscore}{\kern0pt}{\isacharparenright}{\kern0pt}{\isachardot}{\kern0pt}fittingDepth\isactrlsub A\isactrlsub B\isactrlsub S\isactrlsub S\isactrlsub e\isactrlsub n\isactrlsub s\isactrlsub o\isactrlsub r{\isacharparenright}{\kern0pt}{\isachardoublequoteclose}\ {\isadigit{5}}{\isadigit{0}}{\isacharparenright}{\kern0pt}\ \isakeywordTWO{where}\isanewline}%
\SNIP{definition:dotABSSensor-------------3}{%
\ \ {\isachardoublequoteopen}{\isacharparenleft}{\kern0pt}X{\isacharparenright}{\kern0pt}{\isachardot}{\kern0pt}fittingDepth\isactrlsub A\isactrlsub B\isactrlsub S\isactrlsub S\isactrlsub e\isactrlsub n\isactrlsub s\isactrlsub o\isactrlsub r\ {\isasymequiv}\ eval{\isacharunderscore}{\kern0pt}extract\ X\isanewline}%
\SNIP{definition:dotABSSensor-------------4}{%
\ \ \ \ \ \ \ \ \ \ \ \ \ \ \ \ \ \ \ \ \ \ \ \ {\isacharparenleft}{\kern0pt}deref{\isacharunderscore}{\kern0pt}oid\isactrlsub A\isactrlsub B\isactrlsub S\isactrlsub S\isactrlsub e\isactrlsub n\isactrlsub s\isactrlsub o\isactrlsub r\ post\isactrlsub s\isactrlsub t\isactrlsub a\isactrlsub t\isactrlsub e\isanewline}%
\SNIP{definition:dotABSSensor-------------5}{%
\ \ \ \ \ \ \ \ \ \ \ \ \ \ \ \ \ \ \ \ \ \ \ \ \ \ {\isacharparenleft}{\kern0pt}select\isactrlsub A\isactrlsub B\isactrlsub S\isactrlsub S\isactrlsub e\isactrlsub n\isactrlsub s\isactrlsub o\isactrlsub r{\isasymF}{\isasymI}{\isasymT}{\isasymT}{\isasymI}{\isasymN}{\isasymG}{\isasymD}{\isasymE}{\isasymP}{\isasymT}{\isasymH}\ reconst\isactrlsub {\isasymT}\isactrlsub {\isacharunderscore}{\kern0pt}\isactrlsub b\isactrlsub a\isactrlsub s\isactrlsub e{\isacharparenright}{\kern0pt}{\isacharparenright}{\kern0pt}{\isachardoublequoteclose}}%
\SNIP{definition:dotABSSensor-------------0}{%
\setisabellecontext{Brake{\isacharunderscore}{\kern0pt}System}%
\isakeywordONE{definition}\isamarkupfalse%
\ dot\isactrlsub A\isactrlsub B\isactrlsub S\isactrlsub S\isactrlsub e\isactrlsub n\isactrlsub s\isactrlsub o\isactrlsub r{\isasymN}{\isasymU}{\isasymM}{\isasymB}{\isasymE}{\isasymR}{\isasymO}{\isasymF}{\isasymP}{\isasymI}{\isasymN}{\isasymS}\ {\isacharcolon}{\kern0pt}{\isacharcolon}{\kern0pt}\isanewline}%
\SNIP{definition:dotABSSensor-------------1}{%
\ \ {\isachardoublequoteopen}ABSSensor\ {\isasymRightarrow}\ Integer{\isachardoublequoteclose}\isanewline}%
\SNIP{definition:dotABSSensor-------------2}{%
\ \ \ \ \ \ \ \ \ \ \ \ \ \ {\isacharparenleft}{\kern0pt}{\isachardoublequoteopen}{\isacharparenleft}{\kern0pt}{\isadigit{1}}{\isacharparenleft}{\kern0pt}{\isacharunderscore}{\kern0pt}{\isacharparenright}{\kern0pt}{\isachardot}{\kern0pt}numberOfPins\isactrlsub A\isactrlsub B\isactrlsub S\isactrlsub S\isactrlsub e\isactrlsub n\isactrlsub s\isactrlsub o\isactrlsub r{\isacharparenright}{\kern0pt}{\isachardoublequoteclose}\ {\isadigit{5}}{\isadigit{0}}{\isacharparenright}{\kern0pt}\ \isakeywordTWO{where}\isanewline}%
\SNIP{definition:dotABSSensor-------------3}{%
\ \ {\isachardoublequoteopen}{\isacharparenleft}{\kern0pt}X{\isacharparenright}{\kern0pt}{\isachardot}{\kern0pt}numberOfPins\isactrlsub A\isactrlsub B\isactrlsub S\isactrlsub S\isactrlsub e\isactrlsub n\isactrlsub s\isactrlsub o\isactrlsub r\ {\isasymequiv}\ eval{\isacharunderscore}{\kern0pt}extract\ X\isanewline}%
\SNIP{definition:dotABSSensor-------------4}{%
\ \ \ \ \ \ \ \ \ \ \ \ \ \ \ \ \ \ \ \ \ \ \ \ {\isacharparenleft}{\kern0pt}deref{\isacharunderscore}{\kern0pt}oid\isactrlsub A\isactrlsub B\isactrlsub S\isactrlsub S\isactrlsub e\isactrlsub n\isactrlsub s\isactrlsub o\isactrlsub r\ post\isactrlsub s\isactrlsub t\isactrlsub a\isactrlsub t\isactrlsub e\isanewline}%
\SNIP{definition:dotABSSensor-------------5}{%
\ \ \ \ \ \ \ \ \ \ \ \ \ \ \ \ \ \ \ \ \ \ \ \ \ \ {\isacharparenleft}{\kern0pt}select\isactrlsub A\isactrlsub B\isactrlsub S\isactrlsub S\isactrlsub e\isactrlsub n\isactrlsub s\isactrlsub o\isactrlsub r{\isasymN}{\isasymU}{\isasymM}{\isasymB}{\isasymE}{\isasymR}{\isasymO}{\isasymF}{\isasymP}{\isasymI}{\isasymN}{\isasymS}\ reconst\isactrlsub {\isasymT}\isactrlsub {\isacharunderscore}{\kern0pt}\isactrlsub b\isactrlsub a\isactrlsub s\isactrlsub e{\isacharparenright}{\kern0pt}{\isacharparenright}{\kern0pt}{\isachardoublequoteclose}}%
\SNIP{definition:dotABSSensor-----------0}{%
\setisabellecontext{Brake{\isacharunderscore}{\kern0pt}System}%
\isakeywordONE{definition}\isamarkupfalse%
\ dot\isactrlsub A\isactrlsub B\isactrlsub S\isactrlsub S\isactrlsub e\isactrlsub n\isactrlsub s\isactrlsub o\isactrlsub r{\isasymL}{\isasymE}{\isasymN}{\isasymG}{\isasymT}{\isasymH}{\isasymI}{\isasymN}{\isasymM}{\isasymM}\ {\isacharcolon}{\kern0pt}{\isacharcolon}{\kern0pt}\isanewline}%
\SNIP{definition:dotABSSensor-----------1}{%
\ \ {\isachardoublequoteopen}ABSSensor\ {\isasymRightarrow}\ Integer{\isachardoublequoteclose}\isanewline}%
\SNIP{definition:dotABSSensor-----------2}{%
\ \ \ \ \ \ \ \ \ \ \ \ \ \ {\isacharparenleft}{\kern0pt}{\isachardoublequoteopen}{\isacharparenleft}{\kern0pt}{\isadigit{1}}{\isacharparenleft}{\kern0pt}{\isacharunderscore}{\kern0pt}{\isacharparenright}{\kern0pt}{\isachardot}{\kern0pt}lengthInMM\isactrlsub A\isactrlsub B\isactrlsub S\isactrlsub S\isactrlsub e\isactrlsub n\isactrlsub s\isactrlsub o\isactrlsub r{\isacharparenright}{\kern0pt}{\isachardoublequoteclose}\ {\isadigit{5}}{\isadigit{0}}{\isacharparenright}{\kern0pt}\ \isakeywordTWO{where}\isanewline}%
\SNIP{definition:dotABSSensor-----------3}{%
\ \ {\isachardoublequoteopen}{\isacharparenleft}{\kern0pt}X{\isacharparenright}{\kern0pt}{\isachardot}{\kern0pt}lengthInMM\isactrlsub A\isactrlsub B\isactrlsub S\isactrlsub S\isactrlsub e\isactrlsub n\isactrlsub s\isactrlsub o\isactrlsub r\ {\isasymequiv}\ eval{\isacharunderscore}{\kern0pt}extract\ X\isanewline}%
\SNIP{definition:dotABSSensor-----------4}{%
\ \ \ \ \ \ \ \ \ \ \ \ \ \ \ \ \ \ \ \ \ \ \ \ {\isacharparenleft}{\kern0pt}deref{\isacharunderscore}{\kern0pt}oid\isactrlsub A\isactrlsub B\isactrlsub S\isactrlsub S\isactrlsub e\isactrlsub n\isactrlsub s\isactrlsub o\isactrlsub r\ post\isactrlsub s\isactrlsub t\isactrlsub a\isactrlsub t\isactrlsub e\isanewline}%
\SNIP{definition:dotABSSensor-----------5}{%
\ \ \ \ \ \ \ \ \ \ \ \ \ \ \ \ \ \ \ \ \ \ \ \ \ \ {\isacharparenleft}{\kern0pt}select\isactrlsub A\isactrlsub B\isactrlsub S\isactrlsub S\isactrlsub e\isactrlsub n\isactrlsub s\isactrlsub o\isactrlsub r{\isasymL}{\isasymE}{\isasymN}{\isasymG}{\isasymT}{\isasymH}{\isasymI}{\isasymN}{\isasymM}{\isasymM}\ reconst\isactrlsub {\isasymT}\isactrlsub {\isacharunderscore}{\kern0pt}\isactrlsub b\isactrlsub a\isactrlsub s\isactrlsub e{\isacharparenright}{\kern0pt}{\isacharparenright}{\kern0pt}{\isachardoublequoteclose}}%
\SNIP{definition:dotABSSensor------------------at-pre-0}{%
\setisabellecontext{Brake{\isacharunderscore}{\kern0pt}System}%
\isakeywordONE{definition}\isamarkupfalse%
\ dot\isactrlsub A\isactrlsub B\isactrlsub S\isactrlsub S\isactrlsub e\isactrlsub n\isactrlsub s\isactrlsub o\isactrlsub r{\isasymS}{\isasymP}{\isasymE}{\isasymC}{\isasymI}{\isasymF}{\isasymI}{\isasymC}{\isasymA}{\isasymT}{\isasymI}{\isasymO}{\isasymN}{\isasymT}{\isasymY}{\isasymP}{\isasymE}{\isacharunderscore}{\kern0pt}at{\isacharunderscore}{\kern0pt}pre\ {\isacharcolon}{\kern0pt}{\isacharcolon}{\kern0pt}\isanewline}%
\SNIP{definition:dotABSSensor------------------at-pre-1}{%
\ \ {\isachardoublequoteopen}ABSSensor\ {\isasymRightarrow}\ String{\isachardoublequoteclose}\isanewline}%
\SNIP{definition:dotABSSensor------------------at-pre-2}{%
\ \ \ \ \ \ \ \ \ \ \ \ \ \ {\isacharparenleft}{\kern0pt}{\isachardoublequoteopen}{\isacharparenleft}{\kern0pt}{\isadigit{1}}{\isacharparenleft}{\kern0pt}{\isacharunderscore}{\kern0pt}{\isacharparenright}{\kern0pt}{\isachardot}{\kern0pt}specificationType\isactrlsub A\isactrlsub B\isactrlsub S\isactrlsub S\isactrlsub e\isactrlsub n\isactrlsub s\isactrlsub o\isactrlsub r{\isacharat}{\kern0pt}pre{\isacharparenright}{\kern0pt}{\isachardoublequoteclose}\ {\isadigit{5}}{\isadigit{0}}{\isacharparenright}{\kern0pt}\ \isakeywordTWO{where}\isanewline}%
\SNIP{definition:dotABSSensor------------------at-pre-3}{%
\ \ {\isachardoublequoteopen}{\isacharparenleft}{\kern0pt}X{\isacharparenright}{\kern0pt}{\isachardot}{\kern0pt}specificationType\isactrlsub A\isactrlsub B\isactrlsub S\isactrlsub S\isactrlsub e\isactrlsub n\isactrlsub s\isactrlsub o\isactrlsub r{\isacharat}{\kern0pt}pre\ {\isasymequiv}\ eval{\isacharunderscore}{\kern0pt}extract\ X\isanewline}%
\SNIP{definition:dotABSSensor------------------at-pre-4}{%
\ \ \ \ \ \ \ \ \ \ \ \ \ \ \ \ \ \ \ \ \ \ \ \ {\isacharparenleft}{\kern0pt}deref{\isacharunderscore}{\kern0pt}oid\isactrlsub A\isactrlsub B\isactrlsub S\isactrlsub S\isactrlsub e\isactrlsub n\isactrlsub s\isactrlsub o\isactrlsub r\ pre\isactrlsub s\isactrlsub t\isactrlsub a\isactrlsub t\isactrlsub e\isanewline}%
\SNIP{definition:dotABSSensor------------------at-pre-5}{%
\ \ \ \ \ \ \ \ \ \ \ \ \ \ \ \ \ \ \ \ \ \ \ \ \ \ {\isacharparenleft}{\kern0pt}select\isactrlsub A\isactrlsub B\isactrlsub S\isactrlsub S\isactrlsub e\isactrlsub n\isactrlsub s\isactrlsub o\isactrlsub r{\isasymS}{\isasymP}{\isasymE}{\isasymC}{\isasymI}{\isasymF}{\isasymI}{\isasymC}{\isasymA}{\isasymT}{\isasymI}{\isasymO}{\isasymN}{\isasymT}{\isasymY}{\isasymP}{\isasymE}\ reconst\isactrlsub {\isasymT}\isactrlsub {\isacharunderscore}{\kern0pt}\isactrlsub b\isactrlsub a\isactrlsub s\isactrlsub e{\isacharparenright}{\kern0pt}{\isacharparenright}{\kern0pt}{\isachardoublequoteclose}}%
\SNIP{definition:dotABSSensor-----------at-pre-0}{%
\setisabellecontext{Brake{\isacharunderscore}{\kern0pt}System}%
\isakeywordONE{definition}\isamarkupfalse%
\ dot\isactrlsub A\isactrlsub B\isactrlsub S\isactrlsub S\isactrlsub e\isactrlsub n\isactrlsub s\isactrlsub o\isactrlsub r{\isasymO}{\isasymE}{\isasymM}{\isacharunderscore}{\kern0pt}{\isasymN}{\isasymU}{\isasymM}{\isasymB}{\isasymE}{\isasymR}{\isacharunderscore}{\kern0pt}at{\isacharunderscore}{\kern0pt}pre\ {\isacharcolon}{\kern0pt}{\isacharcolon}{\kern0pt}\isanewline}%
\SNIP{definition:dotABSSensor-----------at-pre-1}{%
\ \ {\isachardoublequoteopen}ABSSensor\ {\isasymRightarrow}\ Integer{\isachardoublequoteclose}\isanewline}%
\SNIP{definition:dotABSSensor-----------at-pre-2}{%
\ \ \ \ \ \ \ \ \ \ \ \ \ \ {\isacharparenleft}{\kern0pt}{\isachardoublequoteopen}{\isacharparenleft}{\kern0pt}{\isadigit{1}}{\isacharparenleft}{\kern0pt}{\isacharunderscore}{\kern0pt}{\isacharparenright}{\kern0pt}{\isachardot}{\kern0pt}OEM{\isacharprime}{\kern0pt}{\isacharunderscore}{\kern0pt}number\isactrlsub A\isactrlsub B\isactrlsub S\isactrlsub S\isactrlsub e\isactrlsub n\isactrlsub s\isactrlsub o\isactrlsub r{\isacharat}{\kern0pt}pre{\isacharparenright}{\kern0pt}{\isachardoublequoteclose}\ {\isadigit{5}}{\isadigit{0}}{\isacharparenright}{\kern0pt}\ \isakeywordTWO{where}\isanewline}%
\SNIP{definition:dotABSSensor-----------at-pre-3}{%
\ \ {\isachardoublequoteopen}{\isacharparenleft}{\kern0pt}X{\isacharparenright}{\kern0pt}{\isachardot}{\kern0pt}OEM{\isacharunderscore}{\kern0pt}number\isactrlsub A\isactrlsub B\isactrlsub S\isactrlsub S\isactrlsub e\isactrlsub n\isactrlsub s\isactrlsub o\isactrlsub r{\isacharat}{\kern0pt}pre\ {\isasymequiv}\ eval{\isacharunderscore}{\kern0pt}extract\ X\isanewline}%
\SNIP{definition:dotABSSensor-----------at-pre-4}{%
\ \ \ \ \ \ \ \ \ \ \ \ \ \ \ \ \ \ \ \ \ \ \ \ {\isacharparenleft}{\kern0pt}deref{\isacharunderscore}{\kern0pt}oid\isactrlsub A\isactrlsub B\isactrlsub S\isactrlsub S\isactrlsub e\isactrlsub n\isactrlsub s\isactrlsub o\isactrlsub r\ pre\isactrlsub s\isactrlsub t\isactrlsub a\isactrlsub t\isactrlsub e\isanewline}%
\SNIP{definition:dotABSSensor-----------at-pre-5}{%
\ \ \ \ \ \ \ \ \ \ \ \ \ \ \ \ \ \ \ \ \ \ \ \ \ \ {\isacharparenleft}{\kern0pt}select\isactrlsub A\isactrlsub B\isactrlsub S\isactrlsub S\isactrlsub e\isactrlsub n\isactrlsub s\isactrlsub o\isactrlsub r{\isasymO}{\isasymE}{\isasymM}{\isacharunderscore}{\kern0pt}{\isasymN}{\isasymU}{\isasymM}{\isasymB}{\isasymE}{\isasymR}\ reconst\isactrlsub {\isasymT}\isactrlsub {\isacharunderscore}{\kern0pt}\isactrlsub b\isactrlsub a\isactrlsub s\isactrlsub e{\isacharparenright}{\kern0pt}{\isacharparenright}{\kern0pt}{\isachardoublequoteclose}}%
\SNIP{definition:dotABSSensor----------------at-pre-0}{%
\setisabellecontext{Brake{\isacharunderscore}{\kern0pt}System}%
\isakeywordONE{definition}\isamarkupfalse%
\ dot\isactrlsub A\isactrlsub B\isactrlsub S\isactrlsub S\isactrlsub e\isactrlsub n\isactrlsub s\isactrlsub o\isactrlsub r{\isasymF}{\isasymI}{\isasymT}{\isasymT}{\isasymI}{\isasymN}{\isasymG}{\isasymP}{\isasymO}{\isasymS}{\isasymI}{\isasymT}{\isasymI}{\isasymO}{\isasymN}{\isacharunderscore}{\kern0pt}at{\isacharunderscore}{\kern0pt}pre\ {\isacharcolon}{\kern0pt}{\isacharcolon}{\kern0pt}\isanewline}%
\SNIP{definition:dotABSSensor----------------at-pre-1}{%
\ \ {\isachardoublequoteopen}ABSSensor\ {\isasymRightarrow}\ String{\isachardoublequoteclose}\isanewline}%
\SNIP{definition:dotABSSensor----------------at-pre-2}{%
\ \ \ \ \ \ \ \ \ \ \ \ \ \ {\isacharparenleft}{\kern0pt}{\isachardoublequoteopen}{\isacharparenleft}{\kern0pt}{\isadigit{1}}{\isacharparenleft}{\kern0pt}{\isacharunderscore}{\kern0pt}{\isacharparenright}{\kern0pt}{\isachardot}{\kern0pt}fittingPosition\isactrlsub A\isactrlsub B\isactrlsub S\isactrlsub S\isactrlsub e\isactrlsub n\isactrlsub s\isactrlsub o\isactrlsub r{\isacharat}{\kern0pt}pre{\isacharparenright}{\kern0pt}{\isachardoublequoteclose}\ {\isadigit{5}}{\isadigit{0}}{\isacharparenright}{\kern0pt}\ \isakeywordTWO{where}\isanewline}%
\SNIP{definition:dotABSSensor----------------at-pre-3}{%
\ \ {\isachardoublequoteopen}{\isacharparenleft}{\kern0pt}X{\isacharparenright}{\kern0pt}{\isachardot}{\kern0pt}fittingPosition\isactrlsub A\isactrlsub B\isactrlsub S\isactrlsub S\isactrlsub e\isactrlsub n\isactrlsub s\isactrlsub o\isactrlsub r{\isacharat}{\kern0pt}pre\ {\isasymequiv}\ eval{\isacharunderscore}{\kern0pt}extract\ X\isanewline}%
\SNIP{definition:dotABSSensor----------------at-pre-4}{%
\ \ \ \ \ \ \ \ \ \ \ \ \ \ \ \ \ \ \ \ \ \ \ \ {\isacharparenleft}{\kern0pt}deref{\isacharunderscore}{\kern0pt}oid\isactrlsub A\isactrlsub B\isactrlsub S\isactrlsub S\isactrlsub e\isactrlsub n\isactrlsub s\isactrlsub o\isactrlsub r\ pre\isactrlsub s\isactrlsub t\isactrlsub a\isactrlsub t\isactrlsub e\isanewline}%
\SNIP{definition:dotABSSensor----------------at-pre-5}{%
\ \ \ \ \ \ \ \ \ \ \ \ \ \ \ \ \ \ \ \ \ \ \ \ \ \ {\isacharparenleft}{\kern0pt}select\isactrlsub A\isactrlsub B\isactrlsub S\isactrlsub S\isactrlsub e\isactrlsub n\isactrlsub s\isactrlsub o\isactrlsub r{\isasymF}{\isasymI}{\isasymT}{\isasymT}{\isasymI}{\isasymN}{\isasymG}{\isasymP}{\isasymO}{\isasymS}{\isasymI}{\isasymT}{\isasymI}{\isasymO}{\isasymN}\ reconst\isactrlsub {\isasymT}\isactrlsub {\isacharunderscore}{\kern0pt}\isactrlsub b\isactrlsub a\isactrlsub s\isactrlsub e{\isacharparenright}{\kern0pt}{\isacharparenright}{\kern0pt}{\isachardoublequoteclose}}%
\SNIP{definition:dotABSSensor---at-pre-0}{%
\setisabellecontext{Brake{\isacharunderscore}{\kern0pt}System}%
\isakeywordONE{definition}\isamarkupfalse%
\ dot\isactrlsub A\isactrlsub B\isactrlsub S\isactrlsub S\isactrlsub e\isactrlsub n\isactrlsub s\isactrlsub o\isactrlsub r{\isasymI}{\isasymD}{\isacharunderscore}{\kern0pt}at{\isacharunderscore}{\kern0pt}pre\ {\isacharcolon}{\kern0pt}{\isacharcolon}{\kern0pt}\ {\isachardoublequoteopen}ABSSensor\ {\isasymRightarrow}\ String{\isachardoublequoteclose}\isanewline}%
\SNIP{definition:dotABSSensor---at-pre-1}{%
\ \ \ \ \ \ \ \ \ \ \ \ \ \ {\isacharparenleft}{\kern0pt}{\isachardoublequoteopen}{\isacharparenleft}{\kern0pt}{\isadigit{1}}{\isacharparenleft}{\kern0pt}{\isacharunderscore}{\kern0pt}{\isacharparenright}{\kern0pt}{\isachardot}{\kern0pt}id\isactrlsub A\isactrlsub B\isactrlsub S\isactrlsub S\isactrlsub e\isactrlsub n\isactrlsub s\isactrlsub o\isactrlsub r{\isacharat}{\kern0pt}pre{\isacharparenright}{\kern0pt}{\isachardoublequoteclose}\ {\isadigit{5}}{\isadigit{0}}{\isacharparenright}{\kern0pt}\ \isakeywordTWO{where}\isanewline}%
\SNIP{definition:dotABSSensor---at-pre-2}{%
\ \ {\isachardoublequoteopen}{\isacharparenleft}{\kern0pt}X{\isacharparenright}{\kern0pt}{\isachardot}{\kern0pt}id\isactrlsub A\isactrlsub B\isactrlsub S\isactrlsub S\isactrlsub e\isactrlsub n\isactrlsub s\isactrlsub o\isactrlsub r{\isacharat}{\kern0pt}pre\ {\isasymequiv}\ eval{\isacharunderscore}{\kern0pt}extract\ X\isanewline}%
\SNIP{definition:dotABSSensor---at-pre-3}{%
\ \ \ \ \ \ \ \ \ \ \ \ \ \ \ \ \ \ \ \ \ \ \ \ {\isacharparenleft}{\kern0pt}deref{\isacharunderscore}{\kern0pt}oid\isactrlsub A\isactrlsub B\isactrlsub S\isactrlsub S\isactrlsub e\isactrlsub n\isactrlsub s\isactrlsub o\isactrlsub r\ pre\isactrlsub s\isactrlsub t\isactrlsub a\isactrlsub t\isactrlsub e\isanewline}%
\SNIP{definition:dotABSSensor---at-pre-4}{%
\ \ \ \ \ \ \ \ \ \ \ \ \ \ \ \ \ \ \ \ \ \ \ \ \ \ {\isacharparenleft}{\kern0pt}select\isactrlsub A\isactrlsub B\isactrlsub S\isactrlsub S\isactrlsub e\isactrlsub n\isactrlsub s\isactrlsub o\isactrlsub r{\isasymI}{\isasymD}\ reconst\isactrlsub {\isasymT}\isactrlsub {\isacharunderscore}{\kern0pt}\isactrlsub b\isactrlsub a\isactrlsub s\isactrlsub e{\isacharparenright}{\kern0pt}{\isacharparenright}{\kern0pt}{\isachardoublequoteclose}}%
\SNIP{definition:dotABSSensor-----------at-pre-0}{%
\setisabellecontext{Brake{\isacharunderscore}{\kern0pt}System}%
\isakeywordONE{definition}\isamarkupfalse%
\ dot\isactrlsub A\isactrlsub B\isactrlsub S\isactrlsub S\isactrlsub e\isactrlsub n\isactrlsub s\isactrlsub o\isactrlsub r{\isasymS}{\isasymE}{\isasymN}{\isasymS}{\isasymO}{\isasymR}{\isasymT}{\isasymY}{\isasymP}{\isasymE}{\isacharunderscore}{\kern0pt}at{\isacharunderscore}{\kern0pt}pre\ {\isacharcolon}{\kern0pt}{\isacharcolon}{\kern0pt}\isanewline}%
\SNIP{definition:dotABSSensor-----------at-pre-1}{%
\ \ {\isachardoublequoteopen}ABSSensor\ {\isasymRightarrow}\ String{\isachardoublequoteclose}\isanewline}%
\SNIP{definition:dotABSSensor-----------at-pre-2}{%
\ \ \ \ \ \ \ \ \ \ \ \ \ \ {\isacharparenleft}{\kern0pt}{\isachardoublequoteopen}{\isacharparenleft}{\kern0pt}{\isadigit{1}}{\isacharparenleft}{\kern0pt}{\isacharunderscore}{\kern0pt}{\isacharparenright}{\kern0pt}{\isachardot}{\kern0pt}sensorType\isactrlsub A\isactrlsub B\isactrlsub S\isactrlsub S\isactrlsub e\isactrlsub n\isactrlsub s\isactrlsub o\isactrlsub r{\isacharat}{\kern0pt}pre{\isacharparenright}{\kern0pt}{\isachardoublequoteclose}\ {\isadigit{5}}{\isadigit{0}}{\isacharparenright}{\kern0pt}\ \isakeywordTWO{where}\isanewline}%
\SNIP{definition:dotABSSensor-----------at-pre-3}{%
\ \ {\isachardoublequoteopen}{\isacharparenleft}{\kern0pt}X{\isacharparenright}{\kern0pt}{\isachardot}{\kern0pt}sensorType\isactrlsub A\isactrlsub B\isactrlsub S\isactrlsub S\isactrlsub e\isactrlsub n\isactrlsub s\isactrlsub o\isactrlsub r{\isacharat}{\kern0pt}pre\ {\isasymequiv}\ eval{\isacharunderscore}{\kern0pt}extract\ X\isanewline}%
\SNIP{definition:dotABSSensor-----------at-pre-4}{%
\ \ \ \ \ \ \ \ \ \ \ \ \ \ \ \ \ \ \ \ \ \ \ \ {\isacharparenleft}{\kern0pt}deref{\isacharunderscore}{\kern0pt}oid\isactrlsub A\isactrlsub B\isactrlsub S\isactrlsub S\isactrlsub e\isactrlsub n\isactrlsub s\isactrlsub o\isactrlsub r\ pre\isactrlsub s\isactrlsub t\isactrlsub a\isactrlsub t\isactrlsub e\isanewline}%
\SNIP{definition:dotABSSensor-----------at-pre-5}{%
\ \ \ \ \ \ \ \ \ \ \ \ \ \ \ \ \ \ \ \ \ \ \ \ \ \ {\isacharparenleft}{\kern0pt}select\isactrlsub A\isactrlsub B\isactrlsub S\isactrlsub S\isactrlsub e\isactrlsub n\isactrlsub s\isactrlsub o\isactrlsub r{\isasymS}{\isasymE}{\isasymN}{\isasymS}{\isasymO}{\isasymR}{\isasymT}{\isasymY}{\isasymP}{\isasymE}\ reconst\isactrlsub {\isasymT}\isactrlsub {\isacharunderscore}{\kern0pt}\isactrlsub b\isactrlsub a\isactrlsub s\isactrlsub e{\isacharparenright}{\kern0pt}{\isacharparenright}{\kern0pt}{\isachardoublequoteclose}}%
\SNIP{definition:dotABSSensor-------------at-pre-0}{%
\setisabellecontext{Brake{\isacharunderscore}{\kern0pt}System}%
\isakeywordONE{definition}\isamarkupfalse%
\ dot\isactrlsub A\isactrlsub B\isactrlsub S\isactrlsub S\isactrlsub e\isactrlsub n\isactrlsub s\isactrlsub o\isactrlsub r{\isasymF}{\isasymI}{\isasymT}{\isasymT}{\isasymI}{\isasymN}{\isasymG}{\isasymD}{\isasymE}{\isasymP}{\isasymT}{\isasymH}{\isacharunderscore}{\kern0pt}at{\isacharunderscore}{\kern0pt}pre\ {\isacharcolon}{\kern0pt}{\isacharcolon}{\kern0pt}\isanewline}%
\SNIP{definition:dotABSSensor-------------at-pre-1}{%
\ \ {\isachardoublequoteopen}ABSSensor\ {\isasymRightarrow}\ Integer{\isachardoublequoteclose}\isanewline}%
\SNIP{definition:dotABSSensor-------------at-pre-2}{%
\ \ \ \ \ \ \ \ \ \ \ \ \ \ {\isacharparenleft}{\kern0pt}{\isachardoublequoteopen}{\isacharparenleft}{\kern0pt}{\isadigit{1}}{\isacharparenleft}{\kern0pt}{\isacharunderscore}{\kern0pt}{\isacharparenright}{\kern0pt}{\isachardot}{\kern0pt}fittingDepth\isactrlsub A\isactrlsub B\isactrlsub S\isactrlsub S\isactrlsub e\isactrlsub n\isactrlsub s\isactrlsub o\isactrlsub r{\isacharat}{\kern0pt}pre{\isacharparenright}{\kern0pt}{\isachardoublequoteclose}\ {\isadigit{5}}{\isadigit{0}}{\isacharparenright}{\kern0pt}\ \isakeywordTWO{where}\isanewline}%
\SNIP{definition:dotABSSensor-------------at-pre-3}{%
\ \ {\isachardoublequoteopen}{\isacharparenleft}{\kern0pt}X{\isacharparenright}{\kern0pt}{\isachardot}{\kern0pt}fittingDepth\isactrlsub A\isactrlsub B\isactrlsub S\isactrlsub S\isactrlsub e\isactrlsub n\isactrlsub s\isactrlsub o\isactrlsub r{\isacharat}{\kern0pt}pre\ {\isasymequiv}\ eval{\isacharunderscore}{\kern0pt}extract\ X\isanewline}%
\SNIP{definition:dotABSSensor-------------at-pre-4}{%
\ \ \ \ \ \ \ \ \ \ \ \ \ \ \ \ \ \ \ \ \ \ \ \ {\isacharparenleft}{\kern0pt}deref{\isacharunderscore}{\kern0pt}oid\isactrlsub A\isactrlsub B\isactrlsub S\isactrlsub S\isactrlsub e\isactrlsub n\isactrlsub s\isactrlsub o\isactrlsub r\ pre\isactrlsub s\isactrlsub t\isactrlsub a\isactrlsub t\isactrlsub e\isanewline}%
\SNIP{definition:dotABSSensor-------------at-pre-5}{%
\ \ \ \ \ \ \ \ \ \ \ \ \ \ \ \ \ \ \ \ \ \ \ \ \ \ {\isacharparenleft}{\kern0pt}select\isactrlsub A\isactrlsub B\isactrlsub S\isactrlsub S\isactrlsub e\isactrlsub n\isactrlsub s\isactrlsub o\isactrlsub r{\isasymF}{\isasymI}{\isasymT}{\isasymT}{\isasymI}{\isasymN}{\isasymG}{\isasymD}{\isasymE}{\isasymP}{\isasymT}{\isasymH}\ reconst\isactrlsub {\isasymT}\isactrlsub {\isacharunderscore}{\kern0pt}\isactrlsub b\isactrlsub a\isactrlsub s\isactrlsub e{\isacharparenright}{\kern0pt}{\isacharparenright}{\kern0pt}{\isachardoublequoteclose}}%
\SNIP{definition:dotABSSensor-------------at-pre-0}{%
\setisabellecontext{Brake{\isacharunderscore}{\kern0pt}System}%
\isakeywordONE{definition}\isamarkupfalse%
\ dot\isactrlsub A\isactrlsub B\isactrlsub S\isactrlsub S\isactrlsub e\isactrlsub n\isactrlsub s\isactrlsub o\isactrlsub r{\isasymN}{\isasymU}{\isasymM}{\isasymB}{\isasymE}{\isasymR}{\isasymO}{\isasymF}{\isasymP}{\isasymI}{\isasymN}{\isasymS}{\isacharunderscore}{\kern0pt}at{\isacharunderscore}{\kern0pt}pre\ {\isacharcolon}{\kern0pt}{\isacharcolon}{\kern0pt}\isanewline}%
\SNIP{definition:dotABSSensor-------------at-pre-1}{%
\ \ {\isachardoublequoteopen}ABSSensor\ {\isasymRightarrow}\ Integer{\isachardoublequoteclose}\isanewline}%
\SNIP{definition:dotABSSensor-------------at-pre-2}{%
\ \ \ \ \ \ \ \ \ \ \ \ \ \ {\isacharparenleft}{\kern0pt}{\isachardoublequoteopen}{\isacharparenleft}{\kern0pt}{\isadigit{1}}{\isacharparenleft}{\kern0pt}{\isacharunderscore}{\kern0pt}{\isacharparenright}{\kern0pt}{\isachardot}{\kern0pt}numberOfPins\isactrlsub A\isactrlsub B\isactrlsub S\isactrlsub S\isactrlsub e\isactrlsub n\isactrlsub s\isactrlsub o\isactrlsub r{\isacharat}{\kern0pt}pre{\isacharparenright}{\kern0pt}{\isachardoublequoteclose}\ {\isadigit{5}}{\isadigit{0}}{\isacharparenright}{\kern0pt}\ \isakeywordTWO{where}\isanewline}%
\SNIP{definition:dotABSSensor-------------at-pre-3}{%
\ \ {\isachardoublequoteopen}{\isacharparenleft}{\kern0pt}X{\isacharparenright}{\kern0pt}{\isachardot}{\kern0pt}numberOfPins\isactrlsub A\isactrlsub B\isactrlsub S\isactrlsub S\isactrlsub e\isactrlsub n\isactrlsub s\isactrlsub o\isactrlsub r{\isacharat}{\kern0pt}pre\ {\isasymequiv}\ eval{\isacharunderscore}{\kern0pt}extract\ X\isanewline}%
\SNIP{definition:dotABSSensor-------------at-pre-4}{%
\ \ \ \ \ \ \ \ \ \ \ \ \ \ \ \ \ \ \ \ \ \ \ \ {\isacharparenleft}{\kern0pt}deref{\isacharunderscore}{\kern0pt}oid\isactrlsub A\isactrlsub B\isactrlsub S\isactrlsub S\isactrlsub e\isactrlsub n\isactrlsub s\isactrlsub o\isactrlsub r\ pre\isactrlsub s\isactrlsub t\isactrlsub a\isactrlsub t\isactrlsub e\isanewline}%
\SNIP{definition:dotABSSensor-------------at-pre-5}{%
\ \ \ \ \ \ \ \ \ \ \ \ \ \ \ \ \ \ \ \ \ \ \ \ \ \ {\isacharparenleft}{\kern0pt}select\isactrlsub A\isactrlsub B\isactrlsub S\isactrlsub S\isactrlsub e\isactrlsub n\isactrlsub s\isactrlsub o\isactrlsub r{\isasymN}{\isasymU}{\isasymM}{\isasymB}{\isasymE}{\isasymR}{\isasymO}{\isasymF}{\isasymP}{\isasymI}{\isasymN}{\isasymS}\ reconst\isactrlsub {\isasymT}\isactrlsub {\isacharunderscore}{\kern0pt}\isactrlsub b\isactrlsub a\isactrlsub s\isactrlsub e{\isacharparenright}{\kern0pt}{\isacharparenright}{\kern0pt}{\isachardoublequoteclose}}%
\SNIP{definition:dotABSSensor-----------at-pre-0}{%
\setisabellecontext{Brake{\isacharunderscore}{\kern0pt}System}%
\isakeywordONE{definition}\isamarkupfalse%
\ dot\isactrlsub A\isactrlsub B\isactrlsub S\isactrlsub S\isactrlsub e\isactrlsub n\isactrlsub s\isactrlsub o\isactrlsub r{\isasymL}{\isasymE}{\isasymN}{\isasymG}{\isasymT}{\isasymH}{\isasymI}{\isasymN}{\isasymM}{\isasymM}{\isacharunderscore}{\kern0pt}at{\isacharunderscore}{\kern0pt}pre\ {\isacharcolon}{\kern0pt}{\isacharcolon}{\kern0pt}\isanewline}%
\SNIP{definition:dotABSSensor-----------at-pre-1}{%
\ \ {\isachardoublequoteopen}ABSSensor\ {\isasymRightarrow}\ Integer{\isachardoublequoteclose}\isanewline}%
\SNIP{definition:dotABSSensor-----------at-pre-2}{%
\ \ \ \ \ \ \ \ \ \ \ \ \ \ {\isacharparenleft}{\kern0pt}{\isachardoublequoteopen}{\isacharparenleft}{\kern0pt}{\isadigit{1}}{\isacharparenleft}{\kern0pt}{\isacharunderscore}{\kern0pt}{\isacharparenright}{\kern0pt}{\isachardot}{\kern0pt}lengthInMM\isactrlsub A\isactrlsub B\isactrlsub S\isactrlsub S\isactrlsub e\isactrlsub n\isactrlsub s\isactrlsub o\isactrlsub r{\isacharat}{\kern0pt}pre{\isacharparenright}{\kern0pt}{\isachardoublequoteclose}\ {\isadigit{5}}{\isadigit{0}}{\isacharparenright}{\kern0pt}\ \isakeywordTWO{where}\isanewline}%
\SNIP{definition:dotABSSensor-----------at-pre-3}{%
\ \ {\isachardoublequoteopen}{\isacharparenleft}{\kern0pt}X{\isacharparenright}{\kern0pt}{\isachardot}{\kern0pt}lengthInMM\isactrlsub A\isactrlsub B\isactrlsub S\isactrlsub S\isactrlsub e\isactrlsub n\isactrlsub s\isactrlsub o\isactrlsub r{\isacharat}{\kern0pt}pre\ {\isasymequiv}\ eval{\isacharunderscore}{\kern0pt}extract\ X\isanewline}%
\SNIP{definition:dotABSSensor-----------at-pre-4}{%
\ \ \ \ \ \ \ \ \ \ \ \ \ \ \ \ \ \ \ \ \ \ \ \ {\isacharparenleft}{\kern0pt}deref{\isacharunderscore}{\kern0pt}oid\isactrlsub A\isactrlsub B\isactrlsub S\isactrlsub S\isactrlsub e\isactrlsub n\isactrlsub s\isactrlsub o\isactrlsub r\ pre\isactrlsub s\isactrlsub t\isactrlsub a\isactrlsub t\isactrlsub e\isanewline}%
\SNIP{definition:dotABSSensor-----------at-pre-5}{%
\ \ \ \ \ \ \ \ \ \ \ \ \ \ \ \ \ \ \ \ \ \ \ \ \ \ {\isacharparenleft}{\kern0pt}select\isactrlsub A\isactrlsub B\isactrlsub S\isactrlsub S\isactrlsub e\isactrlsub n\isactrlsub s\isactrlsub o\isactrlsub r{\isasymL}{\isasymE}{\isasymN}{\isasymG}{\isasymT}{\isasymH}{\isasymI}{\isasymN}{\isasymM}{\isasymM}\ reconst\isactrlsub {\isasymT}\isactrlsub {\isacharunderscore}{\kern0pt}\isactrlsub b\isactrlsub a\isactrlsub s\isactrlsub e{\isacharparenright}{\kern0pt}{\isacharparenright}{\kern0pt}{\isachardoublequoteclose}}%
\SNIP{definition:dotBrakeHose------------------0}{%
\setisabellecontext{Brake{\isacharunderscore}{\kern0pt}System}%
\isakeywordONE{definition}\isamarkupfalse%
\ dot\isactrlsub B\isactrlsub r\isactrlsub a\isactrlsub k\isactrlsub e\isactrlsub H\isactrlsub o\isactrlsub s\isactrlsub e{\isasymS}{\isasymP}{\isasymE}{\isasymC}{\isasymI}{\isasymF}{\isasymI}{\isasymC}{\isasymA}{\isasymT}{\isasymI}{\isasymO}{\isasymN}{\isasymT}{\isasymY}{\isasymP}{\isasymE}\ {\isacharcolon}{\kern0pt}{\isacharcolon}{\kern0pt}\isanewline}%
\SNIP{definition:dotBrakeHose------------------1}{%
\ \ {\isachardoublequoteopen}BrakeHose\ {\isasymRightarrow}\ String{\isachardoublequoteclose}\isanewline}%
\SNIP{definition:dotBrakeHose------------------2}{%
\ \ \ \ \ \ \ \ \ \ \ \ \ \ {\isacharparenleft}{\kern0pt}{\isachardoublequoteopen}{\isacharparenleft}{\kern0pt}{\isadigit{1}}{\isacharparenleft}{\kern0pt}{\isacharunderscore}{\kern0pt}{\isacharparenright}{\kern0pt}{\isachardot}{\kern0pt}specificationType\isactrlsub B\isactrlsub r\isactrlsub a\isactrlsub k\isactrlsub e\isactrlsub H\isactrlsub o\isactrlsub s\isactrlsub e{\isacharparenright}{\kern0pt}{\isachardoublequoteclose}\ {\isadigit{5}}{\isadigit{0}}{\isacharparenright}{\kern0pt}\ \isakeywordTWO{where}\isanewline}%
\SNIP{definition:dotBrakeHose------------------3}{%
\ \ {\isachardoublequoteopen}{\isacharparenleft}{\kern0pt}X{\isacharparenright}{\kern0pt}{\isachardot}{\kern0pt}specificationType\isactrlsub B\isactrlsub r\isactrlsub a\isactrlsub k\isactrlsub e\isactrlsub H\isactrlsub o\isactrlsub s\isactrlsub e\ {\isasymequiv}\ eval{\isacharunderscore}{\kern0pt}extract\ X\isanewline}%
\SNIP{definition:dotBrakeHose------------------4}{%
\ \ \ \ \ \ \ \ \ \ \ \ \ \ \ \ \ \ \ \ \ \ \ \ {\isacharparenleft}{\kern0pt}deref{\isacharunderscore}{\kern0pt}oid\isactrlsub B\isactrlsub r\isactrlsub a\isactrlsub k\isactrlsub e\isactrlsub H\isactrlsub o\isactrlsub s\isactrlsub e\ post\isactrlsub s\isactrlsub t\isactrlsub a\isactrlsub t\isactrlsub e\isanewline}%
\SNIP{definition:dotBrakeHose------------------5}{%
\ \ \ \ \ \ \ \ \ \ \ \ \ \ \ \ \ \ \ \ \ \ \ \ \ \ {\isacharparenleft}{\kern0pt}select\isactrlsub B\isactrlsub r\isactrlsub a\isactrlsub k\isactrlsub e\isactrlsub H\isactrlsub o\isactrlsub s\isactrlsub e{\isasymS}{\isasymP}{\isasymE}{\isasymC}{\isasymI}{\isasymF}{\isasymI}{\isasymC}{\isasymA}{\isasymT}{\isasymI}{\isasymO}{\isasymN}{\isasymT}{\isasymY}{\isasymP}{\isasymE}\ reconst\isactrlsub {\isasymT}\isactrlsub {\isacharunderscore}{\kern0pt}\isactrlsub b\isactrlsub a\isactrlsub s\isactrlsub e{\isacharparenright}{\kern0pt}{\isacharparenright}{\kern0pt}{\isachardoublequoteclose}}%
\SNIP{definition:dotBrakeHose-----------0}{%
\setisabellecontext{Brake{\isacharunderscore}{\kern0pt}System}%
\isakeywordONE{definition}\isamarkupfalse%
\ dot\isactrlsub B\isactrlsub r\isactrlsub a\isactrlsub k\isactrlsub e\isactrlsub H\isactrlsub o\isactrlsub s\isactrlsub e{\isasymO}{\isasymE}{\isasymM}{\isacharunderscore}{\kern0pt}{\isasymN}{\isasymU}{\isasymM}{\isasymB}{\isasymE}{\isasymR}\ {\isacharcolon}{\kern0pt}{\isacharcolon}{\kern0pt}\isanewline}%
\SNIP{definition:dotBrakeHose-----------1}{%
\ \ {\isachardoublequoteopen}BrakeHose\ {\isasymRightarrow}\ Integer{\isachardoublequoteclose}\isanewline}%
\SNIP{definition:dotBrakeHose-----------2}{%
\ \ \ \ \ \ \ \ \ \ \ \ \ \ {\isacharparenleft}{\kern0pt}{\isachardoublequoteopen}{\isacharparenleft}{\kern0pt}{\isadigit{1}}{\isacharparenleft}{\kern0pt}{\isacharunderscore}{\kern0pt}{\isacharparenright}{\kern0pt}{\isachardot}{\kern0pt}OEM{\isacharprime}{\kern0pt}{\isacharunderscore}{\kern0pt}number\isactrlsub B\isactrlsub r\isactrlsub a\isactrlsub k\isactrlsub e\isactrlsub H\isactrlsub o\isactrlsub s\isactrlsub e{\isacharparenright}{\kern0pt}{\isachardoublequoteclose}\ {\isadigit{5}}{\isadigit{0}}{\isacharparenright}{\kern0pt}\ \isakeywordTWO{where}\isanewline}%
\SNIP{definition:dotBrakeHose-----------3}{%
\ \ {\isachardoublequoteopen}{\isacharparenleft}{\kern0pt}X{\isacharparenright}{\kern0pt}{\isachardot}{\kern0pt}OEM{\isacharunderscore}{\kern0pt}number\isactrlsub B\isactrlsub r\isactrlsub a\isactrlsub k\isactrlsub e\isactrlsub H\isactrlsub o\isactrlsub s\isactrlsub e\ {\isasymequiv}\ eval{\isacharunderscore}{\kern0pt}extract\ X\isanewline}%
\SNIP{definition:dotBrakeHose-----------4}{%
\ \ \ \ \ \ \ \ \ \ \ \ \ \ \ \ \ \ \ \ \ \ \ \ {\isacharparenleft}{\kern0pt}deref{\isacharunderscore}{\kern0pt}oid\isactrlsub B\isactrlsub r\isactrlsub a\isactrlsub k\isactrlsub e\isactrlsub H\isactrlsub o\isactrlsub s\isactrlsub e\ post\isactrlsub s\isactrlsub t\isactrlsub a\isactrlsub t\isactrlsub e\isanewline}%
\SNIP{definition:dotBrakeHose-----------5}{%
\ \ \ \ \ \ \ \ \ \ \ \ \ \ \ \ \ \ \ \ \ \ \ \ \ \ {\isacharparenleft}{\kern0pt}select\isactrlsub B\isactrlsub r\isactrlsub a\isactrlsub k\isactrlsub e\isactrlsub H\isactrlsub o\isactrlsub s\isactrlsub e{\isasymO}{\isasymE}{\isasymM}{\isacharunderscore}{\kern0pt}{\isasymN}{\isasymU}{\isasymM}{\isasymB}{\isasymE}{\isasymR}\ reconst\isactrlsub {\isasymT}\isactrlsub {\isacharunderscore}{\kern0pt}\isactrlsub b\isactrlsub a\isactrlsub s\isactrlsub e{\isacharparenright}{\kern0pt}{\isacharparenright}{\kern0pt}{\isachardoublequoteclose}}%
\SNIP{definition:dotBrakeHose----------------0}{%
\setisabellecontext{Brake{\isacharunderscore}{\kern0pt}System}%
\isakeywordONE{definition}\isamarkupfalse%
\ dot\isactrlsub B\isactrlsub r\isactrlsub a\isactrlsub k\isactrlsub e\isactrlsub H\isactrlsub o\isactrlsub s\isactrlsub e{\isasymF}{\isasymI}{\isasymT}{\isasymT}{\isasymI}{\isasymN}{\isasymG}{\isasymP}{\isasymO}{\isasymS}{\isasymI}{\isasymT}{\isasymI}{\isasymO}{\isasymN}\ {\isacharcolon}{\kern0pt}{\isacharcolon}{\kern0pt}\isanewline}%
\SNIP{definition:dotBrakeHose----------------1}{%
\ \ {\isachardoublequoteopen}BrakeHose\ {\isasymRightarrow}\ String{\isachardoublequoteclose}\isanewline}%
\SNIP{definition:dotBrakeHose----------------2}{%
\ \ \ \ \ \ \ \ \ \ \ \ \ \ {\isacharparenleft}{\kern0pt}{\isachardoublequoteopen}{\isacharparenleft}{\kern0pt}{\isadigit{1}}{\isacharparenleft}{\kern0pt}{\isacharunderscore}{\kern0pt}{\isacharparenright}{\kern0pt}{\isachardot}{\kern0pt}fittingPosition\isactrlsub B\isactrlsub r\isactrlsub a\isactrlsub k\isactrlsub e\isactrlsub H\isactrlsub o\isactrlsub s\isactrlsub e{\isacharparenright}{\kern0pt}{\isachardoublequoteclose}\ {\isadigit{5}}{\isadigit{0}}{\isacharparenright}{\kern0pt}\ \isakeywordTWO{where}\isanewline}%
\SNIP{definition:dotBrakeHose----------------3}{%
\ \ {\isachardoublequoteopen}{\isacharparenleft}{\kern0pt}X{\isacharparenright}{\kern0pt}{\isachardot}{\kern0pt}fittingPosition\isactrlsub B\isactrlsub r\isactrlsub a\isactrlsub k\isactrlsub e\isactrlsub H\isactrlsub o\isactrlsub s\isactrlsub e\ {\isasymequiv}\ eval{\isacharunderscore}{\kern0pt}extract\ X\isanewline}%
\SNIP{definition:dotBrakeHose----------------4}{%
\ \ \ \ \ \ \ \ \ \ \ \ \ \ \ \ \ \ \ \ \ \ \ \ {\isacharparenleft}{\kern0pt}deref{\isacharunderscore}{\kern0pt}oid\isactrlsub B\isactrlsub r\isactrlsub a\isactrlsub k\isactrlsub e\isactrlsub H\isactrlsub o\isactrlsub s\isactrlsub e\ post\isactrlsub s\isactrlsub t\isactrlsub a\isactrlsub t\isactrlsub e\isanewline}%
\SNIP{definition:dotBrakeHose----------------5}{%
\ \ \ \ \ \ \ \ \ \ \ \ \ \ \ \ \ \ \ \ \ \ \ \ \ \ {\isacharparenleft}{\kern0pt}select\isactrlsub B\isactrlsub r\isactrlsub a\isactrlsub k\isactrlsub e\isactrlsub H\isactrlsub o\isactrlsub s\isactrlsub e{\isasymF}{\isasymI}{\isasymT}{\isasymT}{\isasymI}{\isasymN}{\isasymG}{\isasymP}{\isasymO}{\isasymS}{\isasymI}{\isasymT}{\isasymI}{\isasymO}{\isasymN}\ reconst\isactrlsub {\isasymT}\isactrlsub {\isacharunderscore}{\kern0pt}\isactrlsub b\isactrlsub a\isactrlsub s\isactrlsub e{\isacharparenright}{\kern0pt}{\isacharparenright}{\kern0pt}{\isachardoublequoteclose}}%
\SNIP{definition:dotBrakeHose---0}{%
\setisabellecontext{Brake{\isacharunderscore}{\kern0pt}System}%
\isakeywordONE{definition}\isamarkupfalse%
\ dot\isactrlsub B\isactrlsub r\isactrlsub a\isactrlsub k\isactrlsub e\isactrlsub H\isactrlsub o\isactrlsub s\isactrlsub e{\isasymI}{\isasymD}\ {\isacharcolon}{\kern0pt}{\isacharcolon}{\kern0pt}\ {\isachardoublequoteopen}BrakeHose\ {\isasymRightarrow}\ String{\isachardoublequoteclose}\isanewline}%
\SNIP{definition:dotBrakeHose---1}{%
\ \ \ \ \ \ \ \ \ \ \ \ \ \ {\isacharparenleft}{\kern0pt}{\isachardoublequoteopen}{\isacharparenleft}{\kern0pt}{\isadigit{1}}{\isacharparenleft}{\kern0pt}{\isacharunderscore}{\kern0pt}{\isacharparenright}{\kern0pt}{\isachardot}{\kern0pt}id\isactrlsub B\isactrlsub r\isactrlsub a\isactrlsub k\isactrlsub e\isactrlsub H\isactrlsub o\isactrlsub s\isactrlsub e{\isacharparenright}{\kern0pt}{\isachardoublequoteclose}\ {\isadigit{5}}{\isadigit{0}}{\isacharparenright}{\kern0pt}\ \isakeywordTWO{where}\isanewline}%
\SNIP{definition:dotBrakeHose---2}{%
\ \ {\isachardoublequoteopen}{\isacharparenleft}{\kern0pt}X{\isacharparenright}{\kern0pt}{\isachardot}{\kern0pt}id\isactrlsub B\isactrlsub r\isactrlsub a\isactrlsub k\isactrlsub e\isactrlsub H\isactrlsub o\isactrlsub s\isactrlsub e\ {\isasymequiv}\ eval{\isacharunderscore}{\kern0pt}extract\ X\isanewline}%
\SNIP{definition:dotBrakeHose---3}{%
\ \ \ \ \ \ \ \ \ \ \ \ \ \ \ \ \ \ \ \ \ \ \ \ {\isacharparenleft}{\kern0pt}deref{\isacharunderscore}{\kern0pt}oid\isactrlsub B\isactrlsub r\isactrlsub a\isactrlsub k\isactrlsub e\isactrlsub H\isactrlsub o\isactrlsub s\isactrlsub e\ post\isactrlsub s\isactrlsub t\isactrlsub a\isactrlsub t\isactrlsub e\isanewline}%
\SNIP{definition:dotBrakeHose---4}{%
\ \ \ \ \ \ \ \ \ \ \ \ \ \ \ \ \ \ \ \ \ \ \ \ \ \ {\isacharparenleft}{\kern0pt}select\isactrlsub B\isactrlsub r\isactrlsub a\isactrlsub k\isactrlsub e\isactrlsub H\isactrlsub o\isactrlsub s\isactrlsub e{\isasymI}{\isasymD}\ reconst\isactrlsub {\isasymT}\isactrlsub {\isacharunderscore}{\kern0pt}\isactrlsub b\isactrlsub a\isactrlsub s\isactrlsub e{\isacharparenright}{\kern0pt}{\isacharparenright}{\kern0pt}{\isachardoublequoteclose}}%
\SNIP{definition:dotBrakeHose----------1-0}{%
\setisabellecontext{Brake{\isacharunderscore}{\kern0pt}System}%
\isakeywordONE{definition}\isamarkupfalse%
\ dot\isactrlsub B\isactrlsub r\isactrlsub a\isactrlsub k\isactrlsub e\isactrlsub H\isactrlsub o\isactrlsub s\isactrlsub e{\isasymT}{\isasymH}{\isasymR}{\isasymE}{\isasymA}{\isasymD}{\isasymS}{\isasymI}{\isasymZ}{\isasymE}{\isadigit{1}}\ {\isacharcolon}{\kern0pt}{\isacharcolon}{\kern0pt}\isanewline}%
\SNIP{definition:dotBrakeHose----------1-1}{%
\ \ {\isachardoublequoteopen}BrakeHose\ {\isasymRightarrow}\ String{\isachardoublequoteclose}\isanewline}%
\SNIP{definition:dotBrakeHose----------1-2}{%
\ \ \ \ \ \ \ \ \ \ \ \ \ \ {\isacharparenleft}{\kern0pt}{\isachardoublequoteopen}{\isacharparenleft}{\kern0pt}{\isadigit{1}}{\isacharparenleft}{\kern0pt}{\isacharunderscore}{\kern0pt}{\isacharparenright}{\kern0pt}{\isachardot}{\kern0pt}threadSize{\isadigit{1}}\isactrlsub B\isactrlsub r\isactrlsub a\isactrlsub k\isactrlsub e\isactrlsub H\isactrlsub o\isactrlsub s\isactrlsub e{\isacharparenright}{\kern0pt}{\isachardoublequoteclose}\ {\isadigit{5}}{\isadigit{0}}{\isacharparenright}{\kern0pt}\ \isakeywordTWO{where}\isanewline}%
\SNIP{definition:dotBrakeHose----------1-3}{%
\ \ {\isachardoublequoteopen}{\isacharparenleft}{\kern0pt}X{\isacharparenright}{\kern0pt}{\isachardot}{\kern0pt}threadSize{\isadigit{1}}\isactrlsub B\isactrlsub r\isactrlsub a\isactrlsub k\isactrlsub e\isactrlsub H\isactrlsub o\isactrlsub s\isactrlsub e\ {\isasymequiv}\ eval{\isacharunderscore}{\kern0pt}extract\ X\isanewline}%
\SNIP{definition:dotBrakeHose----------1-4}{%
\ \ \ \ \ \ \ \ \ \ \ \ \ \ \ \ \ \ \ \ \ \ \ \ {\isacharparenleft}{\kern0pt}deref{\isacharunderscore}{\kern0pt}oid\isactrlsub B\isactrlsub r\isactrlsub a\isactrlsub k\isactrlsub e\isactrlsub H\isactrlsub o\isactrlsub s\isactrlsub e\ post\isactrlsub s\isactrlsub t\isactrlsub a\isactrlsub t\isactrlsub e\isanewline}%
\SNIP{definition:dotBrakeHose----------1-5}{%
\ \ \ \ \ \ \ \ \ \ \ \ \ \ \ \ \ \ \ \ \ \ \ \ \ \ {\isacharparenleft}{\kern0pt}select\isactrlsub B\isactrlsub r\isactrlsub a\isactrlsub k\isactrlsub e\isactrlsub H\isactrlsub o\isactrlsub s\isactrlsub e{\isasymT}{\isasymH}{\isasymR}{\isasymE}{\isasymA}{\isasymD}{\isasymS}{\isasymI}{\isasymZ}{\isasymE}{\isadigit{1}}\ reconst\isactrlsub {\isasymT}\isactrlsub {\isacharunderscore}{\kern0pt}\isactrlsub b\isactrlsub a\isactrlsub s\isactrlsub e{\isacharparenright}{\kern0pt}{\isacharparenright}{\kern0pt}{\isachardoublequoteclose}}%
\SNIP{definition:dotBrakeHose----------2-0}{%
\setisabellecontext{Brake{\isacharunderscore}{\kern0pt}System}%
\isakeywordONE{definition}\isamarkupfalse%
\ dot\isactrlsub B\isactrlsub r\isactrlsub a\isactrlsub k\isactrlsub e\isactrlsub H\isactrlsub o\isactrlsub s\isactrlsub e{\isasymT}{\isasymH}{\isasymR}{\isasymE}{\isasymA}{\isasymD}{\isasymS}{\isasymI}{\isasymZ}{\isasymE}{\isadigit{2}}\ {\isacharcolon}{\kern0pt}{\isacharcolon}{\kern0pt}\isanewline}%
\SNIP{definition:dotBrakeHose----------2-1}{%
\ \ {\isachardoublequoteopen}BrakeHose\ {\isasymRightarrow}\ String{\isachardoublequoteclose}\isanewline}%
\SNIP{definition:dotBrakeHose----------2-2}{%
\ \ \ \ \ \ \ \ \ \ \ \ \ \ {\isacharparenleft}{\kern0pt}{\isachardoublequoteopen}{\isacharparenleft}{\kern0pt}{\isadigit{1}}{\isacharparenleft}{\kern0pt}{\isacharunderscore}{\kern0pt}{\isacharparenright}{\kern0pt}{\isachardot}{\kern0pt}threadSize{\isadigit{2}}\isactrlsub B\isactrlsub r\isactrlsub a\isactrlsub k\isactrlsub e\isactrlsub H\isactrlsub o\isactrlsub s\isactrlsub e{\isacharparenright}{\kern0pt}{\isachardoublequoteclose}\ {\isadigit{5}}{\isadigit{0}}{\isacharparenright}{\kern0pt}\ \isakeywordTWO{where}\isanewline}%
\SNIP{definition:dotBrakeHose----------2-3}{%
\ \ {\isachardoublequoteopen}{\isacharparenleft}{\kern0pt}X{\isacharparenright}{\kern0pt}{\isachardot}{\kern0pt}threadSize{\isadigit{2}}\isactrlsub B\isactrlsub r\isactrlsub a\isactrlsub k\isactrlsub e\isactrlsub H\isactrlsub o\isactrlsub s\isactrlsub e\ {\isasymequiv}\ eval{\isacharunderscore}{\kern0pt}extract\ X\isanewline}%
\SNIP{definition:dotBrakeHose----------2-4}{%
\ \ \ \ \ \ \ \ \ \ \ \ \ \ \ \ \ \ \ \ \ \ \ \ {\isacharparenleft}{\kern0pt}deref{\isacharunderscore}{\kern0pt}oid\isactrlsub B\isactrlsub r\isactrlsub a\isactrlsub k\isactrlsub e\isactrlsub H\isactrlsub o\isactrlsub s\isactrlsub e\ post\isactrlsub s\isactrlsub t\isactrlsub a\isactrlsub t\isactrlsub e\isanewline}%
\SNIP{definition:dotBrakeHose----------2-5}{%
\ \ \ \ \ \ \ \ \ \ \ \ \ \ \ \ \ \ \ \ \ \ \ \ \ \ {\isacharparenleft}{\kern0pt}select\isactrlsub B\isactrlsub r\isactrlsub a\isactrlsub k\isactrlsub e\isactrlsub H\isactrlsub o\isactrlsub s\isactrlsub e{\isasymT}{\isasymH}{\isasymR}{\isasymE}{\isasymA}{\isasymD}{\isasymS}{\isasymI}{\isasymZ}{\isasymE}{\isadigit{2}}\ reconst\isactrlsub {\isasymT}\isactrlsub {\isacharunderscore}{\kern0pt}\isactrlsub b\isactrlsub a\isactrlsub s\isactrlsub e{\isacharparenright}{\kern0pt}{\isacharparenright}{\kern0pt}{\isachardoublequoteclose}}%
\SNIP{definition:dotBrakeHose-----------0}{%
\setisabellecontext{Brake{\isacharunderscore}{\kern0pt}System}%
\isakeywordONE{definition}\isamarkupfalse%
\ dot\isactrlsub B\isactrlsub r\isactrlsub a\isactrlsub k\isactrlsub e\isactrlsub H\isactrlsub o\isactrlsub s\isactrlsub e{\isasymL}{\isasymE}{\isasymN}{\isasymG}{\isasymT}{\isasymH}{\isasymI}{\isasymN}{\isasymM}{\isasymM}\ {\isacharcolon}{\kern0pt}{\isacharcolon}{\kern0pt}\isanewline}%
\SNIP{definition:dotBrakeHose-----------1}{%
\ \ {\isachardoublequoteopen}BrakeHose\ {\isasymRightarrow}\ Integer{\isachardoublequoteclose}\isanewline}%
\SNIP{definition:dotBrakeHose-----------2}{%
\ \ \ \ \ \ \ \ \ \ \ \ \ \ {\isacharparenleft}{\kern0pt}{\isachardoublequoteopen}{\isacharparenleft}{\kern0pt}{\isadigit{1}}{\isacharparenleft}{\kern0pt}{\isacharunderscore}{\kern0pt}{\isacharparenright}{\kern0pt}{\isachardot}{\kern0pt}lengthInMM\isactrlsub B\isactrlsub r\isactrlsub a\isactrlsub k\isactrlsub e\isactrlsub H\isactrlsub o\isactrlsub s\isactrlsub e{\isacharparenright}{\kern0pt}{\isachardoublequoteclose}\ {\isadigit{5}}{\isadigit{0}}{\isacharparenright}{\kern0pt}\ \isakeywordTWO{where}\isanewline}%
\SNIP{definition:dotBrakeHose-----------3}{%
\ \ {\isachardoublequoteopen}{\isacharparenleft}{\kern0pt}X{\isacharparenright}{\kern0pt}{\isachardot}{\kern0pt}lengthInMM\isactrlsub B\isactrlsub r\isactrlsub a\isactrlsub k\isactrlsub e\isactrlsub H\isactrlsub o\isactrlsub s\isactrlsub e\ {\isasymequiv}\ eval{\isacharunderscore}{\kern0pt}extract\ X\isanewline}%
\SNIP{definition:dotBrakeHose-----------4}{%
\ \ \ \ \ \ \ \ \ \ \ \ \ \ \ \ \ \ \ \ \ \ \ \ {\isacharparenleft}{\kern0pt}deref{\isacharunderscore}{\kern0pt}oid\isactrlsub B\isactrlsub r\isactrlsub a\isactrlsub k\isactrlsub e\isactrlsub H\isactrlsub o\isactrlsub s\isactrlsub e\ post\isactrlsub s\isactrlsub t\isactrlsub a\isactrlsub t\isactrlsub e\isanewline}%
\SNIP{definition:dotBrakeHose-----------5}{%
\ \ \ \ \ \ \ \ \ \ \ \ \ \ \ \ \ \ \ \ \ \ \ \ \ \ {\isacharparenleft}{\kern0pt}select\isactrlsub B\isactrlsub r\isactrlsub a\isactrlsub k\isactrlsub e\isactrlsub H\isactrlsub o\isactrlsub s\isactrlsub e{\isasymL}{\isasymE}{\isasymN}{\isasymG}{\isasymT}{\isasymH}{\isasymI}{\isasymN}{\isasymM}{\isasymM}\ reconst\isactrlsub {\isasymT}\isactrlsub {\isacharunderscore}{\kern0pt}\isactrlsub b\isactrlsub a\isactrlsub s\isactrlsub e{\isacharparenright}{\kern0pt}{\isacharparenright}{\kern0pt}{\isachardoublequoteclose}}%
\SNIP{definition:dotBrakeHose------------------at-pre-0}{%
\setisabellecontext{Brake{\isacharunderscore}{\kern0pt}System}%
\isakeywordONE{definition}\isamarkupfalse%
\ dot\isactrlsub B\isactrlsub r\isactrlsub a\isactrlsub k\isactrlsub e\isactrlsub H\isactrlsub o\isactrlsub s\isactrlsub e{\isasymS}{\isasymP}{\isasymE}{\isasymC}{\isasymI}{\isasymF}{\isasymI}{\isasymC}{\isasymA}{\isasymT}{\isasymI}{\isasymO}{\isasymN}{\isasymT}{\isasymY}{\isasymP}{\isasymE}{\isacharunderscore}{\kern0pt}at{\isacharunderscore}{\kern0pt}pre\ {\isacharcolon}{\kern0pt}{\isacharcolon}{\kern0pt}\isanewline}%
\SNIP{definition:dotBrakeHose------------------at-pre-1}{%
\ \ {\isachardoublequoteopen}BrakeHose\ {\isasymRightarrow}\ String{\isachardoublequoteclose}\isanewline}%
\SNIP{definition:dotBrakeHose------------------at-pre-2}{%
\ \ \ \ \ \ \ \ \ \ \ \ \ \ {\isacharparenleft}{\kern0pt}{\isachardoublequoteopen}{\isacharparenleft}{\kern0pt}{\isadigit{1}}{\isacharparenleft}{\kern0pt}{\isacharunderscore}{\kern0pt}{\isacharparenright}{\kern0pt}{\isachardot}{\kern0pt}specificationType\isactrlsub B\isactrlsub r\isactrlsub a\isactrlsub k\isactrlsub e\isactrlsub H\isactrlsub o\isactrlsub s\isactrlsub e{\isacharat}{\kern0pt}pre{\isacharparenright}{\kern0pt}{\isachardoublequoteclose}\ {\isadigit{5}}{\isadigit{0}}{\isacharparenright}{\kern0pt}\ \isakeywordTWO{where}\isanewline}%
\SNIP{definition:dotBrakeHose------------------at-pre-3}{%
\ \ {\isachardoublequoteopen}{\isacharparenleft}{\kern0pt}X{\isacharparenright}{\kern0pt}{\isachardot}{\kern0pt}specificationType\isactrlsub B\isactrlsub r\isactrlsub a\isactrlsub k\isactrlsub e\isactrlsub H\isactrlsub o\isactrlsub s\isactrlsub e{\isacharat}{\kern0pt}pre\ {\isasymequiv}\ eval{\isacharunderscore}{\kern0pt}extract\ X\isanewline}%
\SNIP{definition:dotBrakeHose------------------at-pre-4}{%
\ \ \ \ \ \ \ \ \ \ \ \ \ \ \ \ \ \ \ \ \ \ \ \ {\isacharparenleft}{\kern0pt}deref{\isacharunderscore}{\kern0pt}oid\isactrlsub B\isactrlsub r\isactrlsub a\isactrlsub k\isactrlsub e\isactrlsub H\isactrlsub o\isactrlsub s\isactrlsub e\ pre\isactrlsub s\isactrlsub t\isactrlsub a\isactrlsub t\isactrlsub e\isanewline}%
\SNIP{definition:dotBrakeHose------------------at-pre-5}{%
\ \ \ \ \ \ \ \ \ \ \ \ \ \ \ \ \ \ \ \ \ \ \ \ \ \ {\isacharparenleft}{\kern0pt}select\isactrlsub B\isactrlsub r\isactrlsub a\isactrlsub k\isactrlsub e\isactrlsub H\isactrlsub o\isactrlsub s\isactrlsub e{\isasymS}{\isasymP}{\isasymE}{\isasymC}{\isasymI}{\isasymF}{\isasymI}{\isasymC}{\isasymA}{\isasymT}{\isasymI}{\isasymO}{\isasymN}{\isasymT}{\isasymY}{\isasymP}{\isasymE}\ reconst\isactrlsub {\isasymT}\isactrlsub {\isacharunderscore}{\kern0pt}\isactrlsub b\isactrlsub a\isactrlsub s\isactrlsub e{\isacharparenright}{\kern0pt}{\isacharparenright}{\kern0pt}{\isachardoublequoteclose}}%
\SNIP{definition:dotBrakeHose-----------at-pre-0}{%
\setisabellecontext{Brake{\isacharunderscore}{\kern0pt}System}%
\isakeywordONE{definition}\isamarkupfalse%
\ dot\isactrlsub B\isactrlsub r\isactrlsub a\isactrlsub k\isactrlsub e\isactrlsub H\isactrlsub o\isactrlsub s\isactrlsub e{\isasymO}{\isasymE}{\isasymM}{\isacharunderscore}{\kern0pt}{\isasymN}{\isasymU}{\isasymM}{\isasymB}{\isasymE}{\isasymR}{\isacharunderscore}{\kern0pt}at{\isacharunderscore}{\kern0pt}pre\ {\isacharcolon}{\kern0pt}{\isacharcolon}{\kern0pt}\isanewline}%
\SNIP{definition:dotBrakeHose-----------at-pre-1}{%
\ \ {\isachardoublequoteopen}BrakeHose\ {\isasymRightarrow}\ Integer{\isachardoublequoteclose}\isanewline}%
\SNIP{definition:dotBrakeHose-----------at-pre-2}{%
\ \ \ \ \ \ \ \ \ \ \ \ \ \ {\isacharparenleft}{\kern0pt}{\isachardoublequoteopen}{\isacharparenleft}{\kern0pt}{\isadigit{1}}{\isacharparenleft}{\kern0pt}{\isacharunderscore}{\kern0pt}{\isacharparenright}{\kern0pt}{\isachardot}{\kern0pt}OEM{\isacharprime}{\kern0pt}{\isacharunderscore}{\kern0pt}number\isactrlsub B\isactrlsub r\isactrlsub a\isactrlsub k\isactrlsub e\isactrlsub H\isactrlsub o\isactrlsub s\isactrlsub e{\isacharat}{\kern0pt}pre{\isacharparenright}{\kern0pt}{\isachardoublequoteclose}\ {\isadigit{5}}{\isadigit{0}}{\isacharparenright}{\kern0pt}\ \isakeywordTWO{where}\isanewline}%
\SNIP{definition:dotBrakeHose-----------at-pre-3}{%
\ \ {\isachardoublequoteopen}{\isacharparenleft}{\kern0pt}X{\isacharparenright}{\kern0pt}{\isachardot}{\kern0pt}OEM{\isacharunderscore}{\kern0pt}number\isactrlsub B\isactrlsub r\isactrlsub a\isactrlsub k\isactrlsub e\isactrlsub H\isactrlsub o\isactrlsub s\isactrlsub e{\isacharat}{\kern0pt}pre\ {\isasymequiv}\ eval{\isacharunderscore}{\kern0pt}extract\ X\isanewline}%
\SNIP{definition:dotBrakeHose-----------at-pre-4}{%
\ \ \ \ \ \ \ \ \ \ \ \ \ \ \ \ \ \ \ \ \ \ \ \ {\isacharparenleft}{\kern0pt}deref{\isacharunderscore}{\kern0pt}oid\isactrlsub B\isactrlsub r\isactrlsub a\isactrlsub k\isactrlsub e\isactrlsub H\isactrlsub o\isactrlsub s\isactrlsub e\ pre\isactrlsub s\isactrlsub t\isactrlsub a\isactrlsub t\isactrlsub e\isanewline}%
\SNIP{definition:dotBrakeHose-----------at-pre-5}{%
\ \ \ \ \ \ \ \ \ \ \ \ \ \ \ \ \ \ \ \ \ \ \ \ \ \ {\isacharparenleft}{\kern0pt}select\isactrlsub B\isactrlsub r\isactrlsub a\isactrlsub k\isactrlsub e\isactrlsub H\isactrlsub o\isactrlsub s\isactrlsub e{\isasymO}{\isasymE}{\isasymM}{\isacharunderscore}{\kern0pt}{\isasymN}{\isasymU}{\isasymM}{\isasymB}{\isasymE}{\isasymR}\ reconst\isactrlsub {\isasymT}\isactrlsub {\isacharunderscore}{\kern0pt}\isactrlsub b\isactrlsub a\isactrlsub s\isactrlsub e{\isacharparenright}{\kern0pt}{\isacharparenright}{\kern0pt}{\isachardoublequoteclose}}%
\SNIP{definition:dotBrakeHose----------------at-pre-0}{%
\setisabellecontext{Brake{\isacharunderscore}{\kern0pt}System}%
\isakeywordONE{definition}\isamarkupfalse%
\ dot\isactrlsub B\isactrlsub r\isactrlsub a\isactrlsub k\isactrlsub e\isactrlsub H\isactrlsub o\isactrlsub s\isactrlsub e{\isasymF}{\isasymI}{\isasymT}{\isasymT}{\isasymI}{\isasymN}{\isasymG}{\isasymP}{\isasymO}{\isasymS}{\isasymI}{\isasymT}{\isasymI}{\isasymO}{\isasymN}{\isacharunderscore}{\kern0pt}at{\isacharunderscore}{\kern0pt}pre\ {\isacharcolon}{\kern0pt}{\isacharcolon}{\kern0pt}\isanewline}%
\SNIP{definition:dotBrakeHose----------------at-pre-1}{%
\ \ {\isachardoublequoteopen}BrakeHose\ {\isasymRightarrow}\ String{\isachardoublequoteclose}\isanewline}%
\SNIP{definition:dotBrakeHose----------------at-pre-2}{%
\ \ \ \ \ \ \ \ \ \ \ \ \ \ {\isacharparenleft}{\kern0pt}{\isachardoublequoteopen}{\isacharparenleft}{\kern0pt}{\isadigit{1}}{\isacharparenleft}{\kern0pt}{\isacharunderscore}{\kern0pt}{\isacharparenright}{\kern0pt}{\isachardot}{\kern0pt}fittingPosition\isactrlsub B\isactrlsub r\isactrlsub a\isactrlsub k\isactrlsub e\isactrlsub H\isactrlsub o\isactrlsub s\isactrlsub e{\isacharat}{\kern0pt}pre{\isacharparenright}{\kern0pt}{\isachardoublequoteclose}\ {\isadigit{5}}{\isadigit{0}}{\isacharparenright}{\kern0pt}\ \isakeywordTWO{where}\isanewline}%
\SNIP{definition:dotBrakeHose----------------at-pre-3}{%
\ \ {\isachardoublequoteopen}{\isacharparenleft}{\kern0pt}X{\isacharparenright}{\kern0pt}{\isachardot}{\kern0pt}fittingPosition\isactrlsub B\isactrlsub r\isactrlsub a\isactrlsub k\isactrlsub e\isactrlsub H\isactrlsub o\isactrlsub s\isactrlsub e{\isacharat}{\kern0pt}pre\ {\isasymequiv}\ eval{\isacharunderscore}{\kern0pt}extract\ X\isanewline}%
\SNIP{definition:dotBrakeHose----------------at-pre-4}{%
\ \ \ \ \ \ \ \ \ \ \ \ \ \ \ \ \ \ \ \ \ \ \ \ {\isacharparenleft}{\kern0pt}deref{\isacharunderscore}{\kern0pt}oid\isactrlsub B\isactrlsub r\isactrlsub a\isactrlsub k\isactrlsub e\isactrlsub H\isactrlsub o\isactrlsub s\isactrlsub e\ pre\isactrlsub s\isactrlsub t\isactrlsub a\isactrlsub t\isactrlsub e\isanewline}%
\SNIP{definition:dotBrakeHose----------------at-pre-5}{%
\ \ \ \ \ \ \ \ \ \ \ \ \ \ \ \ \ \ \ \ \ \ \ \ \ \ {\isacharparenleft}{\kern0pt}select\isactrlsub B\isactrlsub r\isactrlsub a\isactrlsub k\isactrlsub e\isactrlsub H\isactrlsub o\isactrlsub s\isactrlsub e{\isasymF}{\isasymI}{\isasymT}{\isasymT}{\isasymI}{\isasymN}{\isasymG}{\isasymP}{\isasymO}{\isasymS}{\isasymI}{\isasymT}{\isasymI}{\isasymO}{\isasymN}\ reconst\isactrlsub {\isasymT}\isactrlsub {\isacharunderscore}{\kern0pt}\isactrlsub b\isactrlsub a\isactrlsub s\isactrlsub e{\isacharparenright}{\kern0pt}{\isacharparenright}{\kern0pt}{\isachardoublequoteclose}}%
\SNIP{definition:dotBrakeHose---at-pre-0}{%
\setisabellecontext{Brake{\isacharunderscore}{\kern0pt}System}%
\isakeywordONE{definition}\isamarkupfalse%
\ dot\isactrlsub B\isactrlsub r\isactrlsub a\isactrlsub k\isactrlsub e\isactrlsub H\isactrlsub o\isactrlsub s\isactrlsub e{\isasymI}{\isasymD}{\isacharunderscore}{\kern0pt}at{\isacharunderscore}{\kern0pt}pre\ {\isacharcolon}{\kern0pt}{\isacharcolon}{\kern0pt}\ {\isachardoublequoteopen}BrakeHose\ {\isasymRightarrow}\ String{\isachardoublequoteclose}\isanewline}%
\SNIP{definition:dotBrakeHose---at-pre-1}{%
\ \ \ \ \ \ \ \ \ \ \ \ \ \ {\isacharparenleft}{\kern0pt}{\isachardoublequoteopen}{\isacharparenleft}{\kern0pt}{\isadigit{1}}{\isacharparenleft}{\kern0pt}{\isacharunderscore}{\kern0pt}{\isacharparenright}{\kern0pt}{\isachardot}{\kern0pt}id\isactrlsub B\isactrlsub r\isactrlsub a\isactrlsub k\isactrlsub e\isactrlsub H\isactrlsub o\isactrlsub s\isactrlsub e{\isacharat}{\kern0pt}pre{\isacharparenright}{\kern0pt}{\isachardoublequoteclose}\ {\isadigit{5}}{\isadigit{0}}{\isacharparenright}{\kern0pt}\ \isakeywordTWO{where}\isanewline}%
\SNIP{definition:dotBrakeHose---at-pre-2}{%
\ \ {\isachardoublequoteopen}{\isacharparenleft}{\kern0pt}X{\isacharparenright}{\kern0pt}{\isachardot}{\kern0pt}id\isactrlsub B\isactrlsub r\isactrlsub a\isactrlsub k\isactrlsub e\isactrlsub H\isactrlsub o\isactrlsub s\isactrlsub e{\isacharat}{\kern0pt}pre\ {\isasymequiv}\ eval{\isacharunderscore}{\kern0pt}extract\ X\isanewline}%
\SNIP{definition:dotBrakeHose---at-pre-3}{%
\ \ \ \ \ \ \ \ \ \ \ \ \ \ \ \ \ \ \ \ \ \ \ \ {\isacharparenleft}{\kern0pt}deref{\isacharunderscore}{\kern0pt}oid\isactrlsub B\isactrlsub r\isactrlsub a\isactrlsub k\isactrlsub e\isactrlsub H\isactrlsub o\isactrlsub s\isactrlsub e\ pre\isactrlsub s\isactrlsub t\isactrlsub a\isactrlsub t\isactrlsub e\isanewline}%
\SNIP{definition:dotBrakeHose---at-pre-4}{%
\ \ \ \ \ \ \ \ \ \ \ \ \ \ \ \ \ \ \ \ \ \ \ \ \ \ {\isacharparenleft}{\kern0pt}select\isactrlsub B\isactrlsub r\isactrlsub a\isactrlsub k\isactrlsub e\isactrlsub H\isactrlsub o\isactrlsub s\isactrlsub e{\isasymI}{\isasymD}\ reconst\isactrlsub {\isasymT}\isactrlsub {\isacharunderscore}{\kern0pt}\isactrlsub b\isactrlsub a\isactrlsub s\isactrlsub e{\isacharparenright}{\kern0pt}{\isacharparenright}{\kern0pt}{\isachardoublequoteclose}}%
\SNIP{definition:dotBrakeHose----------1-at-pre-0}{%
\setisabellecontext{Brake{\isacharunderscore}{\kern0pt}System}%
\isakeywordONE{definition}\isamarkupfalse%
\ dot\isactrlsub B\isactrlsub r\isactrlsub a\isactrlsub k\isactrlsub e\isactrlsub H\isactrlsub o\isactrlsub s\isactrlsub e{\isasymT}{\isasymH}{\isasymR}{\isasymE}{\isasymA}{\isasymD}{\isasymS}{\isasymI}{\isasymZ}{\isasymE}{\isadigit{1}}{\isacharunderscore}{\kern0pt}at{\isacharunderscore}{\kern0pt}pre\ {\isacharcolon}{\kern0pt}{\isacharcolon}{\kern0pt}\isanewline}%
\SNIP{definition:dotBrakeHose----------1-at-pre-1}{%
\ \ {\isachardoublequoteopen}BrakeHose\ {\isasymRightarrow}\ String{\isachardoublequoteclose}\isanewline}%
\SNIP{definition:dotBrakeHose----------1-at-pre-2}{%
\ \ \ \ \ \ \ \ \ \ \ \ \ \ {\isacharparenleft}{\kern0pt}{\isachardoublequoteopen}{\isacharparenleft}{\kern0pt}{\isadigit{1}}{\isacharparenleft}{\kern0pt}{\isacharunderscore}{\kern0pt}{\isacharparenright}{\kern0pt}{\isachardot}{\kern0pt}threadSize{\isadigit{1}}\isactrlsub B\isactrlsub r\isactrlsub a\isactrlsub k\isactrlsub e\isactrlsub H\isactrlsub o\isactrlsub s\isactrlsub e{\isacharat}{\kern0pt}pre{\isacharparenright}{\kern0pt}{\isachardoublequoteclose}\ {\isadigit{5}}{\isadigit{0}}{\isacharparenright}{\kern0pt}\ \isakeywordTWO{where}\isanewline}%
\SNIP{definition:dotBrakeHose----------1-at-pre-3}{%
\ \ {\isachardoublequoteopen}{\isacharparenleft}{\kern0pt}X{\isacharparenright}{\kern0pt}{\isachardot}{\kern0pt}threadSize{\isadigit{1}}\isactrlsub B\isactrlsub r\isactrlsub a\isactrlsub k\isactrlsub e\isactrlsub H\isactrlsub o\isactrlsub s\isactrlsub e{\isacharat}{\kern0pt}pre\ {\isasymequiv}\ eval{\isacharunderscore}{\kern0pt}extract\ X\isanewline}%
\SNIP{definition:dotBrakeHose----------1-at-pre-4}{%
\ \ \ \ \ \ \ \ \ \ \ \ \ \ \ \ \ \ \ \ \ \ \ \ {\isacharparenleft}{\kern0pt}deref{\isacharunderscore}{\kern0pt}oid\isactrlsub B\isactrlsub r\isactrlsub a\isactrlsub k\isactrlsub e\isactrlsub H\isactrlsub o\isactrlsub s\isactrlsub e\ pre\isactrlsub s\isactrlsub t\isactrlsub a\isactrlsub t\isactrlsub e\isanewline}%
\SNIP{definition:dotBrakeHose----------1-at-pre-5}{%
\ \ \ \ \ \ \ \ \ \ \ \ \ \ \ \ \ \ \ \ \ \ \ \ \ \ {\isacharparenleft}{\kern0pt}select\isactrlsub B\isactrlsub r\isactrlsub a\isactrlsub k\isactrlsub e\isactrlsub H\isactrlsub o\isactrlsub s\isactrlsub e{\isasymT}{\isasymH}{\isasymR}{\isasymE}{\isasymA}{\isasymD}{\isasymS}{\isasymI}{\isasymZ}{\isasymE}{\isadigit{1}}\ reconst\isactrlsub {\isasymT}\isactrlsub {\isacharunderscore}{\kern0pt}\isactrlsub b\isactrlsub a\isactrlsub s\isactrlsub e{\isacharparenright}{\kern0pt}{\isacharparenright}{\kern0pt}{\isachardoublequoteclose}}%
\SNIP{definition:dotBrakeHose----------2-at-pre-0}{%
\setisabellecontext{Brake{\isacharunderscore}{\kern0pt}System}%
\isakeywordONE{definition}\isamarkupfalse%
\ dot\isactrlsub B\isactrlsub r\isactrlsub a\isactrlsub k\isactrlsub e\isactrlsub H\isactrlsub o\isactrlsub s\isactrlsub e{\isasymT}{\isasymH}{\isasymR}{\isasymE}{\isasymA}{\isasymD}{\isasymS}{\isasymI}{\isasymZ}{\isasymE}{\isadigit{2}}{\isacharunderscore}{\kern0pt}at{\isacharunderscore}{\kern0pt}pre\ {\isacharcolon}{\kern0pt}{\isacharcolon}{\kern0pt}\isanewline}%
\SNIP{definition:dotBrakeHose----------2-at-pre-1}{%
\ \ {\isachardoublequoteopen}BrakeHose\ {\isasymRightarrow}\ String{\isachardoublequoteclose}\isanewline}%
\SNIP{definition:dotBrakeHose----------2-at-pre-2}{%
\ \ \ \ \ \ \ \ \ \ \ \ \ \ {\isacharparenleft}{\kern0pt}{\isachardoublequoteopen}{\isacharparenleft}{\kern0pt}{\isadigit{1}}{\isacharparenleft}{\kern0pt}{\isacharunderscore}{\kern0pt}{\isacharparenright}{\kern0pt}{\isachardot}{\kern0pt}threadSize{\isadigit{2}}\isactrlsub B\isactrlsub r\isactrlsub a\isactrlsub k\isactrlsub e\isactrlsub H\isactrlsub o\isactrlsub s\isactrlsub e{\isacharat}{\kern0pt}pre{\isacharparenright}{\kern0pt}{\isachardoublequoteclose}\ {\isadigit{5}}{\isadigit{0}}{\isacharparenright}{\kern0pt}\ \isakeywordTWO{where}\isanewline}%
\SNIP{definition:dotBrakeHose----------2-at-pre-3}{%
\ \ {\isachardoublequoteopen}{\isacharparenleft}{\kern0pt}X{\isacharparenright}{\kern0pt}{\isachardot}{\kern0pt}threadSize{\isadigit{2}}\isactrlsub B\isactrlsub r\isactrlsub a\isactrlsub k\isactrlsub e\isactrlsub H\isactrlsub o\isactrlsub s\isactrlsub e{\isacharat}{\kern0pt}pre\ {\isasymequiv}\ eval{\isacharunderscore}{\kern0pt}extract\ X\isanewline}%
\SNIP{definition:dotBrakeHose----------2-at-pre-4}{%
\ \ \ \ \ \ \ \ \ \ \ \ \ \ \ \ \ \ \ \ \ \ \ \ {\isacharparenleft}{\kern0pt}deref{\isacharunderscore}{\kern0pt}oid\isactrlsub B\isactrlsub r\isactrlsub a\isactrlsub k\isactrlsub e\isactrlsub H\isactrlsub o\isactrlsub s\isactrlsub e\ pre\isactrlsub s\isactrlsub t\isactrlsub a\isactrlsub t\isactrlsub e\isanewline}%
\SNIP{definition:dotBrakeHose----------2-at-pre-5}{%
\ \ \ \ \ \ \ \ \ \ \ \ \ \ \ \ \ \ \ \ \ \ \ \ \ \ {\isacharparenleft}{\kern0pt}select\isactrlsub B\isactrlsub r\isactrlsub a\isactrlsub k\isactrlsub e\isactrlsub H\isactrlsub o\isactrlsub s\isactrlsub e{\isasymT}{\isasymH}{\isasymR}{\isasymE}{\isasymA}{\isasymD}{\isasymS}{\isasymI}{\isasymZ}{\isasymE}{\isadigit{2}}\ reconst\isactrlsub {\isasymT}\isactrlsub {\isacharunderscore}{\kern0pt}\isactrlsub b\isactrlsub a\isactrlsub s\isactrlsub e{\isacharparenright}{\kern0pt}{\isacharparenright}{\kern0pt}{\isachardoublequoteclose}}%
\SNIP{definition:dotBrakeHose-----------at-pre-0}{%
\setisabellecontext{Brake{\isacharunderscore}{\kern0pt}System}%
\isakeywordONE{definition}\isamarkupfalse%
\ dot\isactrlsub B\isactrlsub r\isactrlsub a\isactrlsub k\isactrlsub e\isactrlsub H\isactrlsub o\isactrlsub s\isactrlsub e{\isasymL}{\isasymE}{\isasymN}{\isasymG}{\isasymT}{\isasymH}{\isasymI}{\isasymN}{\isasymM}{\isasymM}{\isacharunderscore}{\kern0pt}at{\isacharunderscore}{\kern0pt}pre\ {\isacharcolon}{\kern0pt}{\isacharcolon}{\kern0pt}\isanewline}%
\SNIP{definition:dotBrakeHose-----------at-pre-1}{%
\ \ {\isachardoublequoteopen}BrakeHose\ {\isasymRightarrow}\ Integer{\isachardoublequoteclose}\isanewline}%
\SNIP{definition:dotBrakeHose-----------at-pre-2}{%
\ \ \ \ \ \ \ \ \ \ \ \ \ \ {\isacharparenleft}{\kern0pt}{\isachardoublequoteopen}{\isacharparenleft}{\kern0pt}{\isadigit{1}}{\isacharparenleft}{\kern0pt}{\isacharunderscore}{\kern0pt}{\isacharparenright}{\kern0pt}{\isachardot}{\kern0pt}lengthInMM\isactrlsub B\isactrlsub r\isactrlsub a\isactrlsub k\isactrlsub e\isactrlsub H\isactrlsub o\isactrlsub s\isactrlsub e{\isacharat}{\kern0pt}pre{\isacharparenright}{\kern0pt}{\isachardoublequoteclose}\ {\isadigit{5}}{\isadigit{0}}{\isacharparenright}{\kern0pt}\ \isakeywordTWO{where}\isanewline}%
\SNIP{definition:dotBrakeHose-----------at-pre-3}{%
\ \ {\isachardoublequoteopen}{\isacharparenleft}{\kern0pt}X{\isacharparenright}{\kern0pt}{\isachardot}{\kern0pt}lengthInMM\isactrlsub B\isactrlsub r\isactrlsub a\isactrlsub k\isactrlsub e\isactrlsub H\isactrlsub o\isactrlsub s\isactrlsub e{\isacharat}{\kern0pt}pre\ {\isasymequiv}\ eval{\isacharunderscore}{\kern0pt}extract\ X\isanewline}%
\SNIP{definition:dotBrakeHose-----------at-pre-4}{%
\ \ \ \ \ \ \ \ \ \ \ \ \ \ \ \ \ \ \ \ \ \ \ \ {\isacharparenleft}{\kern0pt}deref{\isacharunderscore}{\kern0pt}oid\isactrlsub B\isactrlsub r\isactrlsub a\isactrlsub k\isactrlsub e\isactrlsub H\isactrlsub o\isactrlsub s\isactrlsub e\ pre\isactrlsub s\isactrlsub t\isactrlsub a\isactrlsub t\isactrlsub e\isanewline}%
\SNIP{definition:dotBrakeHose-----------at-pre-5}{%
\ \ \ \ \ \ \ \ \ \ \ \ \ \ \ \ \ \ \ \ \ \ \ \ \ \ {\isacharparenleft}{\kern0pt}select\isactrlsub B\isactrlsub r\isactrlsub a\isactrlsub k\isactrlsub e\isactrlsub H\isactrlsub o\isactrlsub s\isactrlsub e{\isasymL}{\isasymE}{\isasymN}{\isasymG}{\isasymT}{\isasymH}{\isasymI}{\isasymN}{\isasymM}{\isasymM}\ reconst\isactrlsub {\isasymT}\isactrlsub {\isacharunderscore}{\kern0pt}\isactrlsub b\isactrlsub a\isactrlsub s\isactrlsub e{\isacharparenright}{\kern0pt}{\isacharparenright}{\kern0pt}{\isachardoublequoteclose}}%
\SNIP{definition:dotBrakeDisk------------------0}{%
\setisabellecontext{Brake{\isacharunderscore}{\kern0pt}System}%
\isakeywordONE{definition}\isamarkupfalse%
\ dot\isactrlsub B\isactrlsub r\isactrlsub a\isactrlsub k\isactrlsub e\isactrlsub D\isactrlsub i\isactrlsub s\isactrlsub k{\isasymS}{\isasymP}{\isasymE}{\isasymC}{\isasymI}{\isasymF}{\isasymI}{\isasymC}{\isasymA}{\isasymT}{\isasymI}{\isasymO}{\isasymN}{\isasymT}{\isasymY}{\isasymP}{\isasymE}\ {\isacharcolon}{\kern0pt}{\isacharcolon}{\kern0pt}\isanewline}%
\SNIP{definition:dotBrakeDisk------------------1}{%
\ \ {\isachardoublequoteopen}BrakeDisk\ {\isasymRightarrow}\ String{\isachardoublequoteclose}\isanewline}%
\SNIP{definition:dotBrakeDisk------------------2}{%
\ \ \ \ \ \ \ \ \ \ \ \ \ \ {\isacharparenleft}{\kern0pt}{\isachardoublequoteopen}{\isacharparenleft}{\kern0pt}{\isadigit{1}}{\isacharparenleft}{\kern0pt}{\isacharunderscore}{\kern0pt}{\isacharparenright}{\kern0pt}{\isachardot}{\kern0pt}specificationType\isactrlsub B\isactrlsub r\isactrlsub a\isactrlsub k\isactrlsub e\isactrlsub D\isactrlsub i\isactrlsub s\isactrlsub k{\isacharparenright}{\kern0pt}{\isachardoublequoteclose}\ {\isadigit{5}}{\isadigit{0}}{\isacharparenright}{\kern0pt}\ \isakeywordTWO{where}\isanewline}%
\SNIP{definition:dotBrakeDisk------------------3}{%
\ \ {\isachardoublequoteopen}{\isacharparenleft}{\kern0pt}X{\isacharparenright}{\kern0pt}{\isachardot}{\kern0pt}specificationType\isactrlsub B\isactrlsub r\isactrlsub a\isactrlsub k\isactrlsub e\isactrlsub D\isactrlsub i\isactrlsub s\isactrlsub k\ {\isasymequiv}\ eval{\isacharunderscore}{\kern0pt}extract\ X\isanewline}%
\SNIP{definition:dotBrakeDisk------------------4}{%
\ \ \ \ \ \ \ \ \ \ \ \ \ \ \ \ \ \ \ \ \ \ \ \ {\isacharparenleft}{\kern0pt}deref{\isacharunderscore}{\kern0pt}oid\isactrlsub B\isactrlsub r\isactrlsub a\isactrlsub k\isactrlsub e\isactrlsub D\isactrlsub i\isactrlsub s\isactrlsub k\ post\isactrlsub s\isactrlsub t\isactrlsub a\isactrlsub t\isactrlsub e\isanewline}%
\SNIP{definition:dotBrakeDisk------------------5}{%
\ \ \ \ \ \ \ \ \ \ \ \ \ \ \ \ \ \ \ \ \ \ \ \ \ \ {\isacharparenleft}{\kern0pt}select\isactrlsub B\isactrlsub r\isactrlsub a\isactrlsub k\isactrlsub e\isactrlsub D\isactrlsub i\isactrlsub s\isactrlsub k{\isasymS}{\isasymP}{\isasymE}{\isasymC}{\isasymI}{\isasymF}{\isasymI}{\isasymC}{\isasymA}{\isasymT}{\isasymI}{\isasymO}{\isasymN}{\isasymT}{\isasymY}{\isasymP}{\isasymE}\ reconst\isactrlsub {\isasymT}\isactrlsub {\isacharunderscore}{\kern0pt}\isactrlsub b\isactrlsub a\isactrlsub s\isactrlsub e{\isacharparenright}{\kern0pt}{\isacharparenright}{\kern0pt}{\isachardoublequoteclose}}%
\SNIP{definition:dotBrakeDisk-----------0}{%
\setisabellecontext{Brake{\isacharunderscore}{\kern0pt}System}%
\isakeywordONE{definition}\isamarkupfalse%
\ dot\isactrlsub B\isactrlsub r\isactrlsub a\isactrlsub k\isactrlsub e\isactrlsub D\isactrlsub i\isactrlsub s\isactrlsub k{\isasymO}{\isasymE}{\isasymM}{\isacharunderscore}{\kern0pt}{\isasymN}{\isasymU}{\isasymM}{\isasymB}{\isasymE}{\isasymR}\ {\isacharcolon}{\kern0pt}{\isacharcolon}{\kern0pt}\isanewline}%
\SNIP{definition:dotBrakeDisk-----------1}{%
\ \ {\isachardoublequoteopen}BrakeDisk\ {\isasymRightarrow}\ Integer{\isachardoublequoteclose}\isanewline}%
\SNIP{definition:dotBrakeDisk-----------2}{%
\ \ \ \ \ \ \ \ \ \ \ \ \ \ {\isacharparenleft}{\kern0pt}{\isachardoublequoteopen}{\isacharparenleft}{\kern0pt}{\isadigit{1}}{\isacharparenleft}{\kern0pt}{\isacharunderscore}{\kern0pt}{\isacharparenright}{\kern0pt}{\isachardot}{\kern0pt}OEM{\isacharprime}{\kern0pt}{\isacharunderscore}{\kern0pt}number\isactrlsub B\isactrlsub r\isactrlsub a\isactrlsub k\isactrlsub e\isactrlsub D\isactrlsub i\isactrlsub s\isactrlsub k{\isacharparenright}{\kern0pt}{\isachardoublequoteclose}\ {\isadigit{5}}{\isadigit{0}}{\isacharparenright}{\kern0pt}\ \isakeywordTWO{where}\isanewline}%
\SNIP{definition:dotBrakeDisk-----------3}{%
\ \ {\isachardoublequoteopen}{\isacharparenleft}{\kern0pt}X{\isacharparenright}{\kern0pt}{\isachardot}{\kern0pt}OEM{\isacharunderscore}{\kern0pt}number\isactrlsub B\isactrlsub r\isactrlsub a\isactrlsub k\isactrlsub e\isactrlsub D\isactrlsub i\isactrlsub s\isactrlsub k\ {\isasymequiv}\ eval{\isacharunderscore}{\kern0pt}extract\ X\isanewline}%
\SNIP{definition:dotBrakeDisk-----------4}{%
\ \ \ \ \ \ \ \ \ \ \ \ \ \ \ \ \ \ \ \ \ \ \ \ {\isacharparenleft}{\kern0pt}deref{\isacharunderscore}{\kern0pt}oid\isactrlsub B\isactrlsub r\isactrlsub a\isactrlsub k\isactrlsub e\isactrlsub D\isactrlsub i\isactrlsub s\isactrlsub k\ post\isactrlsub s\isactrlsub t\isactrlsub a\isactrlsub t\isactrlsub e\isanewline}%
\SNIP{definition:dotBrakeDisk-----------5}{%
\ \ \ \ \ \ \ \ \ \ \ \ \ \ \ \ \ \ \ \ \ \ \ \ \ \ {\isacharparenleft}{\kern0pt}select\isactrlsub B\isactrlsub r\isactrlsub a\isactrlsub k\isactrlsub e\isactrlsub D\isactrlsub i\isactrlsub s\isactrlsub k{\isasymO}{\isasymE}{\isasymM}{\isacharunderscore}{\kern0pt}{\isasymN}{\isasymU}{\isasymM}{\isasymB}{\isasymE}{\isasymR}\ reconst\isactrlsub {\isasymT}\isactrlsub {\isacharunderscore}{\kern0pt}\isactrlsub b\isactrlsub a\isactrlsub s\isactrlsub e{\isacharparenright}{\kern0pt}{\isacharparenright}{\kern0pt}{\isachardoublequoteclose}}%
\SNIP{definition:dotBrakeDisk----------------0}{%
\setisabellecontext{Brake{\isacharunderscore}{\kern0pt}System}%
\isakeywordONE{definition}\isamarkupfalse%
\ dot\isactrlsub B\isactrlsub r\isactrlsub a\isactrlsub k\isactrlsub e\isactrlsub D\isactrlsub i\isactrlsub s\isactrlsub k{\isasymF}{\isasymI}{\isasymT}{\isasymT}{\isasymI}{\isasymN}{\isasymG}{\isasymP}{\isasymO}{\isasymS}{\isasymI}{\isasymT}{\isasymI}{\isasymO}{\isasymN}\ {\isacharcolon}{\kern0pt}{\isacharcolon}{\kern0pt}\isanewline}%
\SNIP{definition:dotBrakeDisk----------------1}{%
\ \ {\isachardoublequoteopen}BrakeDisk\ {\isasymRightarrow}\ String{\isachardoublequoteclose}\isanewline}%
\SNIP{definition:dotBrakeDisk----------------2}{%
\ \ \ \ \ \ \ \ \ \ \ \ \ \ {\isacharparenleft}{\kern0pt}{\isachardoublequoteopen}{\isacharparenleft}{\kern0pt}{\isadigit{1}}{\isacharparenleft}{\kern0pt}{\isacharunderscore}{\kern0pt}{\isacharparenright}{\kern0pt}{\isachardot}{\kern0pt}fittingPosition\isactrlsub B\isactrlsub r\isactrlsub a\isactrlsub k\isactrlsub e\isactrlsub D\isactrlsub i\isactrlsub s\isactrlsub k{\isacharparenright}{\kern0pt}{\isachardoublequoteclose}\ {\isadigit{5}}{\isadigit{0}}{\isacharparenright}{\kern0pt}\ \isakeywordTWO{where}\isanewline}%
\SNIP{definition:dotBrakeDisk----------------3}{%
\ \ {\isachardoublequoteopen}{\isacharparenleft}{\kern0pt}X{\isacharparenright}{\kern0pt}{\isachardot}{\kern0pt}fittingPosition\isactrlsub B\isactrlsub r\isactrlsub a\isactrlsub k\isactrlsub e\isactrlsub D\isactrlsub i\isactrlsub s\isactrlsub k\ {\isasymequiv}\ eval{\isacharunderscore}{\kern0pt}extract\ X\isanewline}%
\SNIP{definition:dotBrakeDisk----------------4}{%
\ \ \ \ \ \ \ \ \ \ \ \ \ \ \ \ \ \ \ \ \ \ \ \ {\isacharparenleft}{\kern0pt}deref{\isacharunderscore}{\kern0pt}oid\isactrlsub B\isactrlsub r\isactrlsub a\isactrlsub k\isactrlsub e\isactrlsub D\isactrlsub i\isactrlsub s\isactrlsub k\ post\isactrlsub s\isactrlsub t\isactrlsub a\isactrlsub t\isactrlsub e\isanewline}%
\SNIP{definition:dotBrakeDisk----------------5}{%
\ \ \ \ \ \ \ \ \ \ \ \ \ \ \ \ \ \ \ \ \ \ \ \ \ \ {\isacharparenleft}{\kern0pt}select\isactrlsub B\isactrlsub r\isactrlsub a\isactrlsub k\isactrlsub e\isactrlsub D\isactrlsub i\isactrlsub s\isactrlsub k{\isasymF}{\isasymI}{\isasymT}{\isasymT}{\isasymI}{\isasymN}{\isasymG}{\isasymP}{\isasymO}{\isasymS}{\isasymI}{\isasymT}{\isasymI}{\isasymO}{\isasymN}\ reconst\isactrlsub {\isasymT}\isactrlsub {\isacharunderscore}{\kern0pt}\isactrlsub b\isactrlsub a\isactrlsub s\isactrlsub e{\isacharparenright}{\kern0pt}{\isacharparenright}{\kern0pt}{\isachardoublequoteclose}}%
\SNIP{definition:dotBrakeDisk---0}{%
\setisabellecontext{Brake{\isacharunderscore}{\kern0pt}System}%
\isakeywordONE{definition}\isamarkupfalse%
\ dot\isactrlsub B\isactrlsub r\isactrlsub a\isactrlsub k\isactrlsub e\isactrlsub D\isactrlsub i\isactrlsub s\isactrlsub k{\isasymI}{\isasymD}\ {\isacharcolon}{\kern0pt}{\isacharcolon}{\kern0pt}\ {\isachardoublequoteopen}BrakeDisk\ {\isasymRightarrow}\ String{\isachardoublequoteclose}\isanewline}%
\SNIP{definition:dotBrakeDisk---1}{%
\ \ \ \ \ \ \ \ \ \ \ \ \ \ {\isacharparenleft}{\kern0pt}{\isachardoublequoteopen}{\isacharparenleft}{\kern0pt}{\isadigit{1}}{\isacharparenleft}{\kern0pt}{\isacharunderscore}{\kern0pt}{\isacharparenright}{\kern0pt}{\isachardot}{\kern0pt}id\isactrlsub B\isactrlsub r\isactrlsub a\isactrlsub k\isactrlsub e\isactrlsub D\isactrlsub i\isactrlsub s\isactrlsub k{\isacharparenright}{\kern0pt}{\isachardoublequoteclose}\ {\isadigit{5}}{\isadigit{0}}{\isacharparenright}{\kern0pt}\ \isakeywordTWO{where}\isanewline}%
\SNIP{definition:dotBrakeDisk---2}{%
\ \ {\isachardoublequoteopen}{\isacharparenleft}{\kern0pt}X{\isacharparenright}{\kern0pt}{\isachardot}{\kern0pt}id\isactrlsub B\isactrlsub r\isactrlsub a\isactrlsub k\isactrlsub e\isactrlsub D\isactrlsub i\isactrlsub s\isactrlsub k\ {\isasymequiv}\ eval{\isacharunderscore}{\kern0pt}extract\ X\isanewline}%
\SNIP{definition:dotBrakeDisk---3}{%
\ \ \ \ \ \ \ \ \ \ \ \ \ \ \ \ \ \ \ \ \ \ \ \ {\isacharparenleft}{\kern0pt}deref{\isacharunderscore}{\kern0pt}oid\isactrlsub B\isactrlsub r\isactrlsub a\isactrlsub k\isactrlsub e\isactrlsub D\isactrlsub i\isactrlsub s\isactrlsub k\ post\isactrlsub s\isactrlsub t\isactrlsub a\isactrlsub t\isactrlsub e\isanewline}%
\SNIP{definition:dotBrakeDisk---4}{%
\ \ \ \ \ \ \ \ \ \ \ \ \ \ \ \ \ \ \ \ \ \ \ \ \ \ {\isacharparenleft}{\kern0pt}select\isactrlsub B\isactrlsub r\isactrlsub a\isactrlsub k\isactrlsub e\isactrlsub D\isactrlsub i\isactrlsub s\isactrlsub k{\isasymI}{\isasymD}\ reconst\isactrlsub {\isasymT}\isactrlsub {\isacharunderscore}{\kern0pt}\isactrlsub b\isactrlsub a\isactrlsub s\isactrlsub e{\isacharparenright}{\kern0pt}{\isacharparenright}{\kern0pt}{\isachardoublequoteclose}}%
\SNIP{definition:dotBrakeDisk-------------0}{%
\setisabellecontext{Brake{\isacharunderscore}{\kern0pt}System}%
\isakeywordONE{definition}\isamarkupfalse%
\ dot\isactrlsub B\isactrlsub r\isactrlsub a\isactrlsub k\isactrlsub e\isactrlsub D\isactrlsub i\isactrlsub s\isactrlsub k{\isasymD}{\isasymI}{\isasymA}{\isasymM}{\isasymE}{\isasymT}{\isasymE}{\isasymR}{\isasymI}{\isasymN}{\isasymM}{\isasymM}\ {\isacharcolon}{\kern0pt}{\isacharcolon}{\kern0pt}\isanewline}%
\SNIP{definition:dotBrakeDisk-------------1}{%
\ \ {\isachardoublequoteopen}BrakeDisk\ {\isasymRightarrow}\ Integer{\isachardoublequoteclose}\isanewline}%
\SNIP{definition:dotBrakeDisk-------------2}{%
\ \ \ \ \ \ \ \ \ \ \ \ \ \ {\isacharparenleft}{\kern0pt}{\isachardoublequoteopen}{\isacharparenleft}{\kern0pt}{\isadigit{1}}{\isacharparenleft}{\kern0pt}{\isacharunderscore}{\kern0pt}{\isacharparenright}{\kern0pt}{\isachardot}{\kern0pt}diameterInMM\isactrlsub B\isactrlsub r\isactrlsub a\isactrlsub k\isactrlsub e\isactrlsub D\isactrlsub i\isactrlsub s\isactrlsub k{\isacharparenright}{\kern0pt}{\isachardoublequoteclose}\ {\isadigit{5}}{\isadigit{0}}{\isacharparenright}{\kern0pt}\ \isakeywordTWO{where}\isanewline}%
\SNIP{definition:dotBrakeDisk-------------3}{%
\ \ {\isachardoublequoteopen}{\isacharparenleft}{\kern0pt}X{\isacharparenright}{\kern0pt}{\isachardot}{\kern0pt}diameterInMM\isactrlsub B\isactrlsub r\isactrlsub a\isactrlsub k\isactrlsub e\isactrlsub D\isactrlsub i\isactrlsub s\isactrlsub k\ {\isasymequiv}\ eval{\isacharunderscore}{\kern0pt}extract\ X\isanewline}%
\SNIP{definition:dotBrakeDisk-------------4}{%
\ \ \ \ \ \ \ \ \ \ \ \ \ \ \ \ \ \ \ \ \ \ \ \ {\isacharparenleft}{\kern0pt}deref{\isacharunderscore}{\kern0pt}oid\isactrlsub B\isactrlsub r\isactrlsub a\isactrlsub k\isactrlsub e\isactrlsub D\isactrlsub i\isactrlsub s\isactrlsub k\ post\isactrlsub s\isactrlsub t\isactrlsub a\isactrlsub t\isactrlsub e\isanewline}%
\SNIP{definition:dotBrakeDisk-------------5}{%
\ \ \ \ \ \ \ \ \ \ \ \ \ \ \ \ \ \ \ \ \ \ \ \ \ \ {\isacharparenleft}{\kern0pt}select\isactrlsub B\isactrlsub r\isactrlsub a\isactrlsub k\isactrlsub e\isactrlsub D\isactrlsub i\isactrlsub s\isactrlsub k{\isasymD}{\isasymI}{\isasymA}{\isasymM}{\isasymE}{\isasymT}{\isasymE}{\isasymR}{\isasymI}{\isasymN}{\isasymM}{\isasymM}\ reconst\isactrlsub {\isasymT}\isactrlsub {\isacharunderscore}{\kern0pt}\isactrlsub b\isactrlsub a\isactrlsub s\isactrlsub e{\isacharparenright}{\kern0pt}{\isacharparenright}{\kern0pt}{\isachardoublequoteclose}}%
\SNIP{definition:dotBrakeDisk----------------------0}{%
\setisabellecontext{Brake{\isacharunderscore}{\kern0pt}System}%
\isakeywordONE{definition}\isamarkupfalse%
\ dot\isactrlsub B\isactrlsub r\isactrlsub a\isactrlsub k\isactrlsub e\isactrlsub D\isactrlsub i\isactrlsub s\isactrlsub k{\isasymC}{\isasymE}{\isasymN}{\isasymT}{\isasymE}{\isasymR}{\isasymI}{\isasymN}{\isasymG}{\isasymD}{\isasymI}{\isasymA}{\isasymM}{\isasymE}{\isasymT}{\isasymE}{\isasymR}{\isasymI}{\isasymN}{\isasymM}{\isasymM}\ {\isacharcolon}{\kern0pt}{\isacharcolon}{\kern0pt}\isanewline}%
\SNIP{definition:dotBrakeDisk----------------------1}{%
\ \ {\isachardoublequoteopen}BrakeDisk\ {\isasymRightarrow}\ Integer{\isachardoublequoteclose}\isanewline}%
\SNIP{definition:dotBrakeDisk----------------------2}{%
\ \ \ \ \ \ \ \ \ \ \ \ \ \ {\isacharparenleft}{\kern0pt}{\isachardoublequoteopen}{\isacharparenleft}{\kern0pt}{\isadigit{1}}{\isacharparenleft}{\kern0pt}{\isacharunderscore}{\kern0pt}{\isacharparenright}{\kern0pt}{\isachardot}{\kern0pt}centeringDiameterInMM\isactrlsub B\isactrlsub r\isactrlsub a\isactrlsub k\isactrlsub e\isactrlsub D\isactrlsub i\isactrlsub s\isactrlsub k{\isacharparenright}{\kern0pt}{\isachardoublequoteclose}\ {\isadigit{5}}{\isadigit{0}}{\isacharparenright}{\kern0pt}\ \isakeywordTWO{where}\isanewline}%
\SNIP{definition:dotBrakeDisk----------------------3}{%
\ \ {\isachardoublequoteopen}{\isacharparenleft}{\kern0pt}X{\isacharparenright}{\kern0pt}{\isachardot}{\kern0pt}centeringDiameterInMM\isactrlsub B\isactrlsub r\isactrlsub a\isactrlsub k\isactrlsub e\isactrlsub D\isactrlsub i\isactrlsub s\isactrlsub k\ {\isasymequiv}\ eval{\isacharunderscore}{\kern0pt}extract\ X\isanewline}%
\SNIP{definition:dotBrakeDisk----------------------4}{%
\ \ \ \ \ \ \ \ \ \ \ \ \ \ \ \ {\isacharparenleft}{\kern0pt}deref{\isacharunderscore}{\kern0pt}oid\isactrlsub B\isactrlsub r\isactrlsub a\isactrlsub k\isactrlsub e\isactrlsub D\isactrlsub i\isactrlsub s\isactrlsub k\ post\isactrlsub s\isactrlsub t\isactrlsub a\isactrlsub t\isactrlsub e\isanewline}%
\SNIP{definition:dotBrakeDisk----------------------5}{%
\ \ \ \ \ \ \ \ \ \ \ \ \ \ \ \ \ \ {\isacharparenleft}{\kern0pt}select\isactrlsub B\isactrlsub r\isactrlsub a\isactrlsub k\isactrlsub e\isactrlsub D\isactrlsub i\isactrlsub s\isactrlsub k{\isasymC}{\isasymE}{\isasymN}{\isasymT}{\isasymE}{\isasymR}{\isasymI}{\isasymN}{\isasymG}{\isasymD}{\isasymI}{\isasymA}{\isasymM}{\isasymE}{\isasymT}{\isasymE}{\isasymR}{\isasymI}{\isasymN}{\isasymM}{\isasymM}\ reconst\isactrlsub {\isasymT}\isactrlsub {\isacharunderscore}{\kern0pt}\isactrlsub b\isactrlsub a\isactrlsub s\isactrlsub e{\isacharparenright}{\kern0pt}{\isacharparenright}{\kern0pt}{\isachardoublequoteclose}}%
\SNIP{definition:dotBrakeDisk--------------0}{%
\setisabellecontext{Brake{\isacharunderscore}{\kern0pt}System}%
\isakeywordONE{definition}\isamarkupfalse%
\ dot\isactrlsub B\isactrlsub r\isactrlsub a\isactrlsub k\isactrlsub e\isactrlsub D\isactrlsub i\isactrlsub s\isactrlsub k{\isasymR}{\isasymI}{\isasymM}{\isasymH}{\isasymO}{\isasymL}{\isasymE}{\isasymN}{\isasymU}{\isasymM}{\isasymB}{\isasymE}{\isasymR}\ {\isacharcolon}{\kern0pt}{\isacharcolon}{\kern0pt}\isanewline}%
\SNIP{definition:dotBrakeDisk--------------1}{%
\ \ {\isachardoublequoteopen}BrakeDisk\ {\isasymRightarrow}\ Integer{\isachardoublequoteclose}\isanewline}%
\SNIP{definition:dotBrakeDisk--------------2}{%
\ \ \ \ \ \ \ \ \ \ \ \ \ \ {\isacharparenleft}{\kern0pt}{\isachardoublequoteopen}{\isacharparenleft}{\kern0pt}{\isadigit{1}}{\isacharparenleft}{\kern0pt}{\isacharunderscore}{\kern0pt}{\isacharparenright}{\kern0pt}{\isachardot}{\kern0pt}rimHoleNumber\isactrlsub B\isactrlsub r\isactrlsub a\isactrlsub k\isactrlsub e\isactrlsub D\isactrlsub i\isactrlsub s\isactrlsub k{\isacharparenright}{\kern0pt}{\isachardoublequoteclose}\ {\isadigit{5}}{\isadigit{0}}{\isacharparenright}{\kern0pt}\ \isakeywordTWO{where}\isanewline}%
\SNIP{definition:dotBrakeDisk--------------3}{%
\ \ {\isachardoublequoteopen}{\isacharparenleft}{\kern0pt}X{\isacharparenright}{\kern0pt}{\isachardot}{\kern0pt}rimHoleNumber\isactrlsub B\isactrlsub r\isactrlsub a\isactrlsub k\isactrlsub e\isactrlsub D\isactrlsub i\isactrlsub s\isactrlsub k\ {\isasymequiv}\ eval{\isacharunderscore}{\kern0pt}extract\ X\isanewline}%
\SNIP{definition:dotBrakeDisk--------------4}{%
\ \ \ \ \ \ \ \ \ \ \ \ \ \ \ \ \ \ \ \ \ \ \ \ {\isacharparenleft}{\kern0pt}deref{\isacharunderscore}{\kern0pt}oid\isactrlsub B\isactrlsub r\isactrlsub a\isactrlsub k\isactrlsub e\isactrlsub D\isactrlsub i\isactrlsub s\isactrlsub k\ post\isactrlsub s\isactrlsub t\isactrlsub a\isactrlsub t\isactrlsub e\isanewline}%
\SNIP{definition:dotBrakeDisk--------------5}{%
\ \ \ \ \ \ \ \ \ \ \ \ \ \ \ \ \ \ \ \ \ \ \ \ \ \ {\isacharparenleft}{\kern0pt}select\isactrlsub B\isactrlsub r\isactrlsub a\isactrlsub k\isactrlsub e\isactrlsub D\isactrlsub i\isactrlsub s\isactrlsub k{\isasymR}{\isasymI}{\isasymM}{\isasymH}{\isasymO}{\isasymL}{\isasymE}{\isasymN}{\isasymU}{\isasymM}{\isasymB}{\isasymE}{\isasymR}\ reconst\isactrlsub {\isasymT}\isactrlsub {\isacharunderscore}{\kern0pt}\isactrlsub b\isactrlsub a\isactrlsub s\isactrlsub e{\isacharparenright}{\kern0pt}{\isacharparenright}{\kern0pt}{\isachardoublequoteclose}}%
\SNIP{definition:dotBrakeDisk----------------------0}{%
\setisabellecontext{Brake{\isacharunderscore}{\kern0pt}System}%
\isakeywordONE{definition}\isamarkupfalse%
\ dot\isactrlsub B\isactrlsub r\isactrlsub a\isactrlsub k\isactrlsub e\isactrlsub D\isactrlsub i\isactrlsub s\isactrlsub k{\isasymH}{\isasymO}{\isasymL}{\isasymE}{\isasymA}{\isasymR}{\isasymR}{\isasymA}{\isasymN}{\isasymG}{\isasymE}{\isasymM}{\isasymE}{\isasymN}{\isasymT}{\isasymN}{\isasymU}{\isasymM}{\isasymB}{\isasymE}{\isasymR}\ {\isacharcolon}{\kern0pt}{\isacharcolon}{\kern0pt}\isanewline}%
\SNIP{definition:dotBrakeDisk----------------------1}{%
\ \ {\isachardoublequoteopen}BrakeDisk\ {\isasymRightarrow}\ Integer{\isachardoublequoteclose}\isanewline}%
\SNIP{definition:dotBrakeDisk----------------------2}{%
\ \ \ \ \ \ \ \ \ \ \ \ \ \ {\isacharparenleft}{\kern0pt}{\isachardoublequoteopen}{\isacharparenleft}{\kern0pt}{\isadigit{1}}{\isacharparenleft}{\kern0pt}{\isacharunderscore}{\kern0pt}{\isacharparenright}{\kern0pt}{\isachardot}{\kern0pt}holeArrangementNumber\isactrlsub B\isactrlsub r\isactrlsub a\isactrlsub k\isactrlsub e\isactrlsub D\isactrlsub i\isactrlsub s\isactrlsub k{\isacharparenright}{\kern0pt}{\isachardoublequoteclose}\ {\isadigit{5}}{\isadigit{0}}{\isacharparenright}{\kern0pt}\ \isakeywordTWO{where}\isanewline}%
\SNIP{definition:dotBrakeDisk----------------------3}{%
\ \ {\isachardoublequoteopen}{\isacharparenleft}{\kern0pt}X{\isacharparenright}{\kern0pt}{\isachardot}{\kern0pt}holeArrangementNumber\isactrlsub B\isactrlsub r\isactrlsub a\isactrlsub k\isactrlsub e\isactrlsub D\isactrlsub i\isactrlsub s\isactrlsub k\ {\isasymequiv}\ eval{\isacharunderscore}{\kern0pt}extract\ X\isanewline}%
\SNIP{definition:dotBrakeDisk----------------------4}{%
\ \ \ \ \ \ \ \ \ \ \ \ \ \ \ \ {\isacharparenleft}{\kern0pt}deref{\isacharunderscore}{\kern0pt}oid\isactrlsub B\isactrlsub r\isactrlsub a\isactrlsub k\isactrlsub e\isactrlsub D\isactrlsub i\isactrlsub s\isactrlsub k\ post\isactrlsub s\isactrlsub t\isactrlsub a\isactrlsub t\isactrlsub e\isanewline}%
\SNIP{definition:dotBrakeDisk----------------------5}{%
\ \ \ \ \ \ \ \ \ \ \ \ \ \ \ \ \ \ {\isacharparenleft}{\kern0pt}select\isactrlsub B\isactrlsub r\isactrlsub a\isactrlsub k\isactrlsub e\isactrlsub D\isactrlsub i\isactrlsub s\isactrlsub k{\isasymH}{\isasymO}{\isasymL}{\isasymE}{\isasymA}{\isasymR}{\isasymR}{\isasymA}{\isasymN}{\isasymG}{\isasymE}{\isasymM}{\isasymE}{\isasymN}{\isasymT}{\isasymN}{\isasymU}{\isasymM}{\isasymB}{\isasymE}{\isasymR}\ reconst\isactrlsub {\isasymT}\isactrlsub {\isacharunderscore}{\kern0pt}\isactrlsub b\isactrlsub a\isactrlsub s\isactrlsub e{\isacharparenright}{\kern0pt}{\isacharparenright}{\kern0pt}{\isachardoublequoteclose}}%
\SNIP{definition:dotBrakeDisk-------------------0}{%
\setisabellecontext{Brake{\isacharunderscore}{\kern0pt}System}%
\isakeywordONE{definition}\isamarkupfalse%
\ dot\isactrlsub B\isactrlsub r\isactrlsub a\isactrlsub k\isactrlsub e\isactrlsub D\isactrlsub i\isactrlsub s\isactrlsub k{\isasymB}{\isasymO}{\isasymL}{\isasymT}{\isasymH}{\isasymO}{\isasymL}{\isasymE}{\isasymC}{\isasymI}{\isasymR}{\isasymC}{\isasymL}{\isasymE}{\isasymI}{\isasymN}{\isasymM}{\isasymM}\ {\isacharcolon}{\kern0pt}{\isacharcolon}{\kern0pt}\isanewline}%
\SNIP{definition:dotBrakeDisk-------------------1}{%
\ \ {\isachardoublequoteopen}BrakeDisk\ {\isasymRightarrow}\ Integer{\isachardoublequoteclose}\isanewline}%
\SNIP{definition:dotBrakeDisk-------------------2}{%
\ \ \ \ \ \ \ \ \ \ \ \ \ \ {\isacharparenleft}{\kern0pt}{\isachardoublequoteopen}{\isacharparenleft}{\kern0pt}{\isadigit{1}}{\isacharparenleft}{\kern0pt}{\isacharunderscore}{\kern0pt}{\isacharparenright}{\kern0pt}{\isachardot}{\kern0pt}boltHoleCircleInMM\isactrlsub B\isactrlsub r\isactrlsub a\isactrlsub k\isactrlsub e\isactrlsub D\isactrlsub i\isactrlsub s\isactrlsub k{\isacharparenright}{\kern0pt}{\isachardoublequoteclose}\ {\isadigit{5}}{\isadigit{0}}{\isacharparenright}{\kern0pt}\ \isakeywordTWO{where}\isanewline}%
\SNIP{definition:dotBrakeDisk-------------------3}{%
\ \ {\isachardoublequoteopen}{\isacharparenleft}{\kern0pt}X{\isacharparenright}{\kern0pt}{\isachardot}{\kern0pt}boltHoleCircleInMM\isactrlsub B\isactrlsub r\isactrlsub a\isactrlsub k\isactrlsub e\isactrlsub D\isactrlsub i\isactrlsub s\isactrlsub k\ {\isasymequiv}\ eval{\isacharunderscore}{\kern0pt}extract\ X\isanewline}%
\SNIP{definition:dotBrakeDisk-------------------4}{%
\ \ \ \ \ \ \ \ \ \ \ \ \ \ \ \ \ \ \ \ \ \ \ \ {\isacharparenleft}{\kern0pt}deref{\isacharunderscore}{\kern0pt}oid\isactrlsub B\isactrlsub r\isactrlsub a\isactrlsub k\isactrlsub e\isactrlsub D\isactrlsub i\isactrlsub s\isactrlsub k\ post\isactrlsub s\isactrlsub t\isactrlsub a\isactrlsub t\isactrlsub e\isanewline}%
\SNIP{definition:dotBrakeDisk-------------------5}{%
\ \ \ \ \ \ \ \ \ \ \ \ \ \ \ \ \ \ \ \ \ \ \ \ \ \ {\isacharparenleft}{\kern0pt}select\isactrlsub B\isactrlsub r\isactrlsub a\isactrlsub k\isactrlsub e\isactrlsub D\isactrlsub i\isactrlsub s\isactrlsub k{\isasymB}{\isasymO}{\isasymL}{\isasymT}{\isasymH}{\isasymO}{\isasymL}{\isasymE}{\isasymC}{\isasymI}{\isasymR}{\isasymC}{\isasymL}{\isasymE}{\isasymI}{\isasymN}{\isasymM}{\isasymM}\ reconst\isactrlsub {\isasymT}\isactrlsub {\isacharunderscore}{\kern0pt}\isactrlsub b\isactrlsub a\isactrlsub s\isactrlsub e{\isacharparenright}{\kern0pt}{\isacharparenright}{\kern0pt}{\isachardoublequoteclose}}%
\SNIP{definition:dotBrakeDisk-----------------------0}{%
\setisabellecontext{Brake{\isacharunderscore}{\kern0pt}System}%
\isakeywordONE{definition}\isamarkupfalse%
\ dot\isactrlsub B\isactrlsub r\isactrlsub a\isactrlsub k\isactrlsub e\isactrlsub D\isactrlsub i\isactrlsub s\isactrlsub k{\isasymB}{\isasymR}{\isasymA}{\isasymK}{\isasymE}{\isasymD}{\isasymI}{\isasymS}{\isasymK}{\isasymT}{\isasymH}{\isasymI}{\isasymC}{\isasymK}{\isasymN}{\isasymE}{\isasymS}{\isasymS}{\isasymI}{\isasymN}{\isasymM}{\isasymM}\ {\isacharcolon}{\kern0pt}{\isacharcolon}{\kern0pt}\isanewline}%
\SNIP{definition:dotBrakeDisk-----------------------1}{%
\ \ {\isachardoublequoteopen}BrakeDisk\ {\isasymRightarrow}\ Integer{\isachardoublequoteclose}\isanewline}%
\SNIP{definition:dotBrakeDisk-----------------------2}{%
\ \ \ \ \ \ \ \ \ \ \ \ \ \ {\isacharparenleft}{\kern0pt}{\isachardoublequoteopen}{\isacharparenleft}{\kern0pt}{\isadigit{1}}{\isacharparenleft}{\kern0pt}{\isacharunderscore}{\kern0pt}{\isacharparenright}{\kern0pt}{\isachardot}{\kern0pt}brakeDiskThicknessInMM\isactrlsub B\isactrlsub r\isactrlsub a\isactrlsub k\isactrlsub e\isactrlsub D\isactrlsub i\isactrlsub s\isactrlsub k{\isacharparenright}{\kern0pt}{\isachardoublequoteclose}\ {\isadigit{5}}{\isadigit{0}}{\isacharparenright}{\kern0pt}\ \isakeywordTWO{where}\isanewline}%
\SNIP{definition:dotBrakeDisk-----------------------3}{%
\ \ {\isachardoublequoteopen}{\isacharparenleft}{\kern0pt}X{\isacharparenright}{\kern0pt}{\isachardot}{\kern0pt}brakeDiskThicknessInMM\isactrlsub B\isactrlsub r\isactrlsub a\isactrlsub k\isactrlsub e\isactrlsub D\isactrlsub i\isactrlsub s\isactrlsub k\ {\isasymequiv}\ eval{\isacharunderscore}{\kern0pt}extract\ X\isanewline}%
\SNIP{definition:dotBrakeDisk-----------------------4}{%
\ \ \ \ \ \ \ \ \ \ \ \ \ \ \ \ {\isacharparenleft}{\kern0pt}deref{\isacharunderscore}{\kern0pt}oid\isactrlsub B\isactrlsub r\isactrlsub a\isactrlsub k\isactrlsub e\isactrlsub D\isactrlsub i\isactrlsub s\isactrlsub k\ post\isactrlsub s\isactrlsub t\isactrlsub a\isactrlsub t\isactrlsub e\isanewline}%
\SNIP{definition:dotBrakeDisk-----------------------5}{%
\ \ \ \ \ \ \ \ \ \ \ \ \ \ \ \ \ \ {\isacharparenleft}{\kern0pt}select\isactrlsub B\isactrlsub r\isactrlsub a\isactrlsub k\isactrlsub e\isactrlsub D\isactrlsub i\isactrlsub s\isactrlsub k{\isasymB}{\isasymR}{\isasymA}{\isasymK}{\isasymE}{\isasymD}{\isasymI}{\isasymS}{\isasymK}{\isasymT}{\isasymH}{\isasymI}{\isasymC}{\isasymK}{\isasymN}{\isasymE}{\isasymS}{\isasymS}{\isasymI}{\isasymN}{\isasymM}{\isasymM}\ reconst\isactrlsub {\isasymT}\isactrlsub {\isacharunderscore}{\kern0pt}\isactrlsub b\isactrlsub a\isactrlsub s\isactrlsub e{\isacharparenright}{\kern0pt}{\isacharparenright}{\kern0pt}{\isachardoublequoteclose}}%
\SNIP{definition:dotBrakeDisk---------------------0}{%
\setisabellecontext{Brake{\isacharunderscore}{\kern0pt}System}%
\isakeywordONE{definition}\isamarkupfalse%
\ dot\isactrlsub B\isactrlsub r\isactrlsub a\isactrlsub k\isactrlsub e\isactrlsub D\isactrlsub i\isactrlsub s\isactrlsub k{\isasymM}{\isasymI}{\isasymN}{\isasymI}{\isasymM}{\isasymU}{\isasymM}{\isasymT}{\isasymH}{\isasymI}{\isasymC}{\isasymK}{\isasymN}{\isasymE}{\isasymS}{\isasymS}{\isasymI}{\isasymN}{\isasymM}{\isasymM}\ {\isacharcolon}{\kern0pt}{\isacharcolon}{\kern0pt}\isanewline}%
\SNIP{definition:dotBrakeDisk---------------------1}{%
\ \ {\isachardoublequoteopen}BrakeDisk\ {\isasymRightarrow}\ Integer{\isachardoublequoteclose}\isanewline}%
\SNIP{definition:dotBrakeDisk---------------------2}{%
\ \ \ \ \ \ \ \ \ \ \ \ \ \ {\isacharparenleft}{\kern0pt}{\isachardoublequoteopen}{\isacharparenleft}{\kern0pt}{\isadigit{1}}{\isacharparenleft}{\kern0pt}{\isacharunderscore}{\kern0pt}{\isacharparenright}{\kern0pt}{\isachardot}{\kern0pt}minimumThicknessInMM\isactrlsub B\isactrlsub r\isactrlsub a\isactrlsub k\isactrlsub e\isactrlsub D\isactrlsub i\isactrlsub s\isactrlsub k{\isacharparenright}{\kern0pt}{\isachardoublequoteclose}\ {\isadigit{5}}{\isadigit{0}}{\isacharparenright}{\kern0pt}\ \isakeywordTWO{where}\isanewline}%
\SNIP{definition:dotBrakeDisk---------------------3}{%
\ \ {\isachardoublequoteopen}{\isacharparenleft}{\kern0pt}X{\isacharparenright}{\kern0pt}{\isachardot}{\kern0pt}minimumThicknessInMM\isactrlsub B\isactrlsub r\isactrlsub a\isactrlsub k\isactrlsub e\isactrlsub D\isactrlsub i\isactrlsub s\isactrlsub k\ {\isasymequiv}\ eval{\isacharunderscore}{\kern0pt}extract\ X\isanewline}%
\SNIP{definition:dotBrakeDisk---------------------4}{%
\ \ \ \ \ \ \ \ \ \ \ \ \ \ \ \ {\isacharparenleft}{\kern0pt}deref{\isacharunderscore}{\kern0pt}oid\isactrlsub B\isactrlsub r\isactrlsub a\isactrlsub k\isactrlsub e\isactrlsub D\isactrlsub i\isactrlsub s\isactrlsub k\ post\isactrlsub s\isactrlsub t\isactrlsub a\isactrlsub t\isactrlsub e\isanewline}%
\SNIP{definition:dotBrakeDisk---------------------5}{%
\ \ \ \ \ \ \ \ \ \ \ \ \ \ \ \ \ \ {\isacharparenleft}{\kern0pt}select\isactrlsub B\isactrlsub r\isactrlsub a\isactrlsub k\isactrlsub e\isactrlsub D\isactrlsub i\isactrlsub s\isactrlsub k{\isasymM}{\isasymI}{\isasymN}{\isasymI}{\isasymM}{\isasymU}{\isasymM}{\isasymT}{\isasymH}{\isasymI}{\isasymC}{\isasymK}{\isasymN}{\isasymE}{\isasymS}{\isasymS}{\isasymI}{\isasymN}{\isasymM}{\isasymM}\ reconst\isactrlsub {\isasymT}\isactrlsub {\isacharunderscore}{\kern0pt}\isactrlsub b\isactrlsub a\isactrlsub s\isactrlsub e{\isacharparenright}{\kern0pt}{\isacharparenright}{\kern0pt}{\isachardoublequoteclose}}%
\SNIP{definition:dotBrakeDisk-----------0}{%
\setisabellecontext{Brake{\isacharunderscore}{\kern0pt}System}%
\isakeywordONE{definition}\isamarkupfalse%
\ dot\isactrlsub B\isactrlsub r\isactrlsub a\isactrlsub k\isactrlsub e\isactrlsub D\isactrlsub i\isactrlsub s\isactrlsub k{\isasymV}{\isasymE}{\isasymN}{\isasymT}{\isasymI}{\isasymL}{\isasymA}{\isasymT}{\isasymE}{\isasymD}\ {\isacharcolon}{\kern0pt}{\isacharcolon}{\kern0pt}\isanewline}%
\SNIP{definition:dotBrakeDisk-----------1}{%
\ \ {\isachardoublequoteopen}BrakeDisk\ {\isasymRightarrow}\ Boolean{\isachardoublequoteclose}\isanewline}%
\SNIP{definition:dotBrakeDisk-----------2}{%
\ \ \ \ \ \ \ \ \ \ \ \ \ \ {\isacharparenleft}{\kern0pt}{\isachardoublequoteopen}{\isacharparenleft}{\kern0pt}{\isadigit{1}}{\isacharparenleft}{\kern0pt}{\isacharunderscore}{\kern0pt}{\isacharparenright}{\kern0pt}{\isachardot}{\kern0pt}ventilated\isactrlsub B\isactrlsub r\isactrlsub a\isactrlsub k\isactrlsub e\isactrlsub D\isactrlsub i\isactrlsub s\isactrlsub k{\isacharparenright}{\kern0pt}{\isachardoublequoteclose}\ {\isadigit{5}}{\isadigit{0}}{\isacharparenright}{\kern0pt}\ \isakeywordTWO{where}\isanewline}%
\SNIP{definition:dotBrakeDisk-----------3}{%
\ \ {\isachardoublequoteopen}{\isacharparenleft}{\kern0pt}X{\isacharparenright}{\kern0pt}{\isachardot}{\kern0pt}ventilated\isactrlsub B\isactrlsub r\isactrlsub a\isactrlsub k\isactrlsub e\isactrlsub D\isactrlsub i\isactrlsub s\isactrlsub k\ {\isasymequiv}\ eval{\isacharunderscore}{\kern0pt}extract\ X\isanewline}%
\SNIP{definition:dotBrakeDisk-----------4}{%
\ \ \ \ \ \ \ \ \ \ \ \ \ \ \ \ \ \ \ \ \ \ \ \ {\isacharparenleft}{\kern0pt}deref{\isacharunderscore}{\kern0pt}oid\isactrlsub B\isactrlsub r\isactrlsub a\isactrlsub k\isactrlsub e\isactrlsub D\isactrlsub i\isactrlsub s\isactrlsub k\ post\isactrlsub s\isactrlsub t\isactrlsub a\isactrlsub t\isactrlsub e\isanewline}%
\SNIP{definition:dotBrakeDisk-----------5}{%
\ \ \ \ \ \ \ \ \ \ \ \ \ \ \ \ \ \ \ \ \ \ \ \ \ \ {\isacharparenleft}{\kern0pt}select\isactrlsub B\isactrlsub r\isactrlsub a\isactrlsub k\isactrlsub e\isactrlsub D\isactrlsub i\isactrlsub s\isactrlsub k{\isasymV}{\isasymE}{\isasymN}{\isasymT}{\isasymI}{\isasymL}{\isasymA}{\isasymT}{\isasymE}{\isasymD}\ reconst\isactrlsub {\isasymT}\isactrlsub {\isacharunderscore}{\kern0pt}\isactrlsub b\isactrlsub a\isactrlsub s\isactrlsub e{\isacharparenright}{\kern0pt}{\isacharparenright}{\kern0pt}{\isachardoublequoteclose}}%
\SNIP{definition:dotBrakeDisk------------------at-pre-0}{%
\setisabellecontext{Brake{\isacharunderscore}{\kern0pt}System}%
\isakeywordONE{definition}\isamarkupfalse%
\ dot\isactrlsub B\isactrlsub r\isactrlsub a\isactrlsub k\isactrlsub e\isactrlsub D\isactrlsub i\isactrlsub s\isactrlsub k{\isasymS}{\isasymP}{\isasymE}{\isasymC}{\isasymI}{\isasymF}{\isasymI}{\isasymC}{\isasymA}{\isasymT}{\isasymI}{\isasymO}{\isasymN}{\isasymT}{\isasymY}{\isasymP}{\isasymE}{\isacharunderscore}{\kern0pt}at{\isacharunderscore}{\kern0pt}pre\ {\isacharcolon}{\kern0pt}{\isacharcolon}{\kern0pt}\isanewline}%
\SNIP{definition:dotBrakeDisk------------------at-pre-1}{%
\ \ {\isachardoublequoteopen}BrakeDisk\ {\isasymRightarrow}\ String{\isachardoublequoteclose}\isanewline}%
\SNIP{definition:dotBrakeDisk------------------at-pre-2}{%
\ \ \ \ \ \ \ \ \ \ \ \ \ \ {\isacharparenleft}{\kern0pt}{\isachardoublequoteopen}{\isacharparenleft}{\kern0pt}{\isadigit{1}}{\isacharparenleft}{\kern0pt}{\isacharunderscore}{\kern0pt}{\isacharparenright}{\kern0pt}{\isachardot}{\kern0pt}specificationType\isactrlsub B\isactrlsub r\isactrlsub a\isactrlsub k\isactrlsub e\isactrlsub D\isactrlsub i\isactrlsub s\isactrlsub k{\isacharat}{\kern0pt}pre{\isacharparenright}{\kern0pt}{\isachardoublequoteclose}\ {\isadigit{5}}{\isadigit{0}}{\isacharparenright}{\kern0pt}\ \isakeywordTWO{where}\isanewline}%
\SNIP{definition:dotBrakeDisk------------------at-pre-3}{%
\ \ {\isachardoublequoteopen}{\isacharparenleft}{\kern0pt}X{\isacharparenright}{\kern0pt}{\isachardot}{\kern0pt}specificationType\isactrlsub B\isactrlsub r\isactrlsub a\isactrlsub k\isactrlsub e\isactrlsub D\isactrlsub i\isactrlsub s\isactrlsub k{\isacharat}{\kern0pt}pre\ {\isasymequiv}\ eval{\isacharunderscore}{\kern0pt}extract\ X\isanewline}%
\SNIP{definition:dotBrakeDisk------------------at-pre-4}{%
\ \ \ \ \ \ \ \ \ \ \ \ \ \ \ \ \ \ \ \ \ \ \ \ {\isacharparenleft}{\kern0pt}deref{\isacharunderscore}{\kern0pt}oid\isactrlsub B\isactrlsub r\isactrlsub a\isactrlsub k\isactrlsub e\isactrlsub D\isactrlsub i\isactrlsub s\isactrlsub k\ pre\isactrlsub s\isactrlsub t\isactrlsub a\isactrlsub t\isactrlsub e\isanewline}%
\SNIP{definition:dotBrakeDisk------------------at-pre-5}{%
\ \ \ \ \ \ \ \ \ \ \ \ \ \ \ \ \ \ \ \ \ \ \ \ \ \ {\isacharparenleft}{\kern0pt}select\isactrlsub B\isactrlsub r\isactrlsub a\isactrlsub k\isactrlsub e\isactrlsub D\isactrlsub i\isactrlsub s\isactrlsub k{\isasymS}{\isasymP}{\isasymE}{\isasymC}{\isasymI}{\isasymF}{\isasymI}{\isasymC}{\isasymA}{\isasymT}{\isasymI}{\isasymO}{\isasymN}{\isasymT}{\isasymY}{\isasymP}{\isasymE}\ reconst\isactrlsub {\isasymT}\isactrlsub {\isacharunderscore}{\kern0pt}\isactrlsub b\isactrlsub a\isactrlsub s\isactrlsub e{\isacharparenright}{\kern0pt}{\isacharparenright}{\kern0pt}{\isachardoublequoteclose}}%
\SNIP{definition:dotBrakeDisk-----------at-pre-0}{%
\setisabellecontext{Brake{\isacharunderscore}{\kern0pt}System}%
\isakeywordONE{definition}\isamarkupfalse%
\ dot\isactrlsub B\isactrlsub r\isactrlsub a\isactrlsub k\isactrlsub e\isactrlsub D\isactrlsub i\isactrlsub s\isactrlsub k{\isasymO}{\isasymE}{\isasymM}{\isacharunderscore}{\kern0pt}{\isasymN}{\isasymU}{\isasymM}{\isasymB}{\isasymE}{\isasymR}{\isacharunderscore}{\kern0pt}at{\isacharunderscore}{\kern0pt}pre\ {\isacharcolon}{\kern0pt}{\isacharcolon}{\kern0pt}\isanewline}%
\SNIP{definition:dotBrakeDisk-----------at-pre-1}{%
\ \ {\isachardoublequoteopen}BrakeDisk\ {\isasymRightarrow}\ Integer{\isachardoublequoteclose}\isanewline}%
\SNIP{definition:dotBrakeDisk-----------at-pre-2}{%
\ \ \ \ \ \ \ \ \ \ \ \ \ \ {\isacharparenleft}{\kern0pt}{\isachardoublequoteopen}{\isacharparenleft}{\kern0pt}{\isadigit{1}}{\isacharparenleft}{\kern0pt}{\isacharunderscore}{\kern0pt}{\isacharparenright}{\kern0pt}{\isachardot}{\kern0pt}OEM{\isacharprime}{\kern0pt}{\isacharunderscore}{\kern0pt}number\isactrlsub B\isactrlsub r\isactrlsub a\isactrlsub k\isactrlsub e\isactrlsub D\isactrlsub i\isactrlsub s\isactrlsub k{\isacharat}{\kern0pt}pre{\isacharparenright}{\kern0pt}{\isachardoublequoteclose}\ {\isadigit{5}}{\isadigit{0}}{\isacharparenright}{\kern0pt}\ \isakeywordTWO{where}\isanewline}%
\SNIP{definition:dotBrakeDisk-----------at-pre-3}{%
\ \ {\isachardoublequoteopen}{\isacharparenleft}{\kern0pt}X{\isacharparenright}{\kern0pt}{\isachardot}{\kern0pt}OEM{\isacharunderscore}{\kern0pt}number\isactrlsub B\isactrlsub r\isactrlsub a\isactrlsub k\isactrlsub e\isactrlsub D\isactrlsub i\isactrlsub s\isactrlsub k{\isacharat}{\kern0pt}pre\ {\isasymequiv}\ eval{\isacharunderscore}{\kern0pt}extract\ X\isanewline}%
\SNIP{definition:dotBrakeDisk-----------at-pre-4}{%
\ \ \ \ \ \ \ \ \ \ \ \ \ \ \ \ \ \ \ \ \ \ \ \ {\isacharparenleft}{\kern0pt}deref{\isacharunderscore}{\kern0pt}oid\isactrlsub B\isactrlsub r\isactrlsub a\isactrlsub k\isactrlsub e\isactrlsub D\isactrlsub i\isactrlsub s\isactrlsub k\ pre\isactrlsub s\isactrlsub t\isactrlsub a\isactrlsub t\isactrlsub e\isanewline}%
\SNIP{definition:dotBrakeDisk-----------at-pre-5}{%
\ \ \ \ \ \ \ \ \ \ \ \ \ \ \ \ \ \ \ \ \ \ \ \ \ \ {\isacharparenleft}{\kern0pt}select\isactrlsub B\isactrlsub r\isactrlsub a\isactrlsub k\isactrlsub e\isactrlsub D\isactrlsub i\isactrlsub s\isactrlsub k{\isasymO}{\isasymE}{\isasymM}{\isacharunderscore}{\kern0pt}{\isasymN}{\isasymU}{\isasymM}{\isasymB}{\isasymE}{\isasymR}\ reconst\isactrlsub {\isasymT}\isactrlsub {\isacharunderscore}{\kern0pt}\isactrlsub b\isactrlsub a\isactrlsub s\isactrlsub e{\isacharparenright}{\kern0pt}{\isacharparenright}{\kern0pt}{\isachardoublequoteclose}}%
\SNIP{definition:dotBrakeDisk----------------at-pre-0}{%
\setisabellecontext{Brake{\isacharunderscore}{\kern0pt}System}%
\isakeywordONE{definition}\isamarkupfalse%
\ dot\isactrlsub B\isactrlsub r\isactrlsub a\isactrlsub k\isactrlsub e\isactrlsub D\isactrlsub i\isactrlsub s\isactrlsub k{\isasymF}{\isasymI}{\isasymT}{\isasymT}{\isasymI}{\isasymN}{\isasymG}{\isasymP}{\isasymO}{\isasymS}{\isasymI}{\isasymT}{\isasymI}{\isasymO}{\isasymN}{\isacharunderscore}{\kern0pt}at{\isacharunderscore}{\kern0pt}pre\ {\isacharcolon}{\kern0pt}{\isacharcolon}{\kern0pt}\isanewline}%
\SNIP{definition:dotBrakeDisk----------------at-pre-1}{%
\ \ {\isachardoublequoteopen}BrakeDisk\ {\isasymRightarrow}\ String{\isachardoublequoteclose}\isanewline}%
\SNIP{definition:dotBrakeDisk----------------at-pre-2}{%
\ \ \ \ \ \ \ \ \ \ \ \ \ \ {\isacharparenleft}{\kern0pt}{\isachardoublequoteopen}{\isacharparenleft}{\kern0pt}{\isadigit{1}}{\isacharparenleft}{\kern0pt}{\isacharunderscore}{\kern0pt}{\isacharparenright}{\kern0pt}{\isachardot}{\kern0pt}fittingPosition\isactrlsub B\isactrlsub r\isactrlsub a\isactrlsub k\isactrlsub e\isactrlsub D\isactrlsub i\isactrlsub s\isactrlsub k{\isacharat}{\kern0pt}pre{\isacharparenright}{\kern0pt}{\isachardoublequoteclose}\ {\isadigit{5}}{\isadigit{0}}{\isacharparenright}{\kern0pt}\ \isakeywordTWO{where}\isanewline}%
\SNIP{definition:dotBrakeDisk----------------at-pre-3}{%
\ \ {\isachardoublequoteopen}{\isacharparenleft}{\kern0pt}X{\isacharparenright}{\kern0pt}{\isachardot}{\kern0pt}fittingPosition\isactrlsub B\isactrlsub r\isactrlsub a\isactrlsub k\isactrlsub e\isactrlsub D\isactrlsub i\isactrlsub s\isactrlsub k{\isacharat}{\kern0pt}pre\ {\isasymequiv}\ eval{\isacharunderscore}{\kern0pt}extract\ X\isanewline}%
\SNIP{definition:dotBrakeDisk----------------at-pre-4}{%
\ \ \ \ \ \ \ \ \ \ \ \ \ \ \ \ \ \ \ \ \ \ \ \ {\isacharparenleft}{\kern0pt}deref{\isacharunderscore}{\kern0pt}oid\isactrlsub B\isactrlsub r\isactrlsub a\isactrlsub k\isactrlsub e\isactrlsub D\isactrlsub i\isactrlsub s\isactrlsub k\ pre\isactrlsub s\isactrlsub t\isactrlsub a\isactrlsub t\isactrlsub e\isanewline}%
\SNIP{definition:dotBrakeDisk----------------at-pre-5}{%
\ \ \ \ \ \ \ \ \ \ \ \ \ \ \ \ \ \ \ \ \ \ \ \ \ \ {\isacharparenleft}{\kern0pt}select\isactrlsub B\isactrlsub r\isactrlsub a\isactrlsub k\isactrlsub e\isactrlsub D\isactrlsub i\isactrlsub s\isactrlsub k{\isasymF}{\isasymI}{\isasymT}{\isasymT}{\isasymI}{\isasymN}{\isasymG}{\isasymP}{\isasymO}{\isasymS}{\isasymI}{\isasymT}{\isasymI}{\isasymO}{\isasymN}\ reconst\isactrlsub {\isasymT}\isactrlsub {\isacharunderscore}{\kern0pt}\isactrlsub b\isactrlsub a\isactrlsub s\isactrlsub e{\isacharparenright}{\kern0pt}{\isacharparenright}{\kern0pt}{\isachardoublequoteclose}}%
\SNIP{definition:dotBrakeDisk---at-pre-0}{%
\setisabellecontext{Brake{\isacharunderscore}{\kern0pt}System}%
\isakeywordONE{definition}\isamarkupfalse%
\ dot\isactrlsub B\isactrlsub r\isactrlsub a\isactrlsub k\isactrlsub e\isactrlsub D\isactrlsub i\isactrlsub s\isactrlsub k{\isasymI}{\isasymD}{\isacharunderscore}{\kern0pt}at{\isacharunderscore}{\kern0pt}pre\ {\isacharcolon}{\kern0pt}{\isacharcolon}{\kern0pt}\ {\isachardoublequoteopen}BrakeDisk\ {\isasymRightarrow}\ String{\isachardoublequoteclose}\isanewline}%
\SNIP{definition:dotBrakeDisk---at-pre-1}{%
\ \ \ \ \ \ \ \ \ \ \ \ \ \ {\isacharparenleft}{\kern0pt}{\isachardoublequoteopen}{\isacharparenleft}{\kern0pt}{\isadigit{1}}{\isacharparenleft}{\kern0pt}{\isacharunderscore}{\kern0pt}{\isacharparenright}{\kern0pt}{\isachardot}{\kern0pt}id\isactrlsub B\isactrlsub r\isactrlsub a\isactrlsub k\isactrlsub e\isactrlsub D\isactrlsub i\isactrlsub s\isactrlsub k{\isacharat}{\kern0pt}pre{\isacharparenright}{\kern0pt}{\isachardoublequoteclose}\ {\isadigit{5}}{\isadigit{0}}{\isacharparenright}{\kern0pt}\ \isakeywordTWO{where}\isanewline}%
\SNIP{definition:dotBrakeDisk---at-pre-2}{%
\ \ {\isachardoublequoteopen}{\isacharparenleft}{\kern0pt}X{\isacharparenright}{\kern0pt}{\isachardot}{\kern0pt}id\isactrlsub B\isactrlsub r\isactrlsub a\isactrlsub k\isactrlsub e\isactrlsub D\isactrlsub i\isactrlsub s\isactrlsub k{\isacharat}{\kern0pt}pre\ {\isasymequiv}\ eval{\isacharunderscore}{\kern0pt}extract\ X\isanewline}%
\SNIP{definition:dotBrakeDisk---at-pre-3}{%
\ \ \ \ \ \ \ \ \ \ \ \ \ \ \ \ \ \ \ \ \ \ \ \ {\isacharparenleft}{\kern0pt}deref{\isacharunderscore}{\kern0pt}oid\isactrlsub B\isactrlsub r\isactrlsub a\isactrlsub k\isactrlsub e\isactrlsub D\isactrlsub i\isactrlsub s\isactrlsub k\ pre\isactrlsub s\isactrlsub t\isactrlsub a\isactrlsub t\isactrlsub e\isanewline}%
\SNIP{definition:dotBrakeDisk---at-pre-4}{%
\ \ \ \ \ \ \ \ \ \ \ \ \ \ \ \ \ \ \ \ \ \ \ \ \ \ {\isacharparenleft}{\kern0pt}select\isactrlsub B\isactrlsub r\isactrlsub a\isactrlsub k\isactrlsub e\isactrlsub D\isactrlsub i\isactrlsub s\isactrlsub k{\isasymI}{\isasymD}\ reconst\isactrlsub {\isasymT}\isactrlsub {\isacharunderscore}{\kern0pt}\isactrlsub b\isactrlsub a\isactrlsub s\isactrlsub e{\isacharparenright}{\kern0pt}{\isacharparenright}{\kern0pt}{\isachardoublequoteclose}}%
\SNIP{definition:dotBrakeDisk-------------at-pre-0}{%
\setisabellecontext{Brake{\isacharunderscore}{\kern0pt}System}%
\isakeywordONE{definition}\isamarkupfalse%
\ dot\isactrlsub B\isactrlsub r\isactrlsub a\isactrlsub k\isactrlsub e\isactrlsub D\isactrlsub i\isactrlsub s\isactrlsub k{\isasymD}{\isasymI}{\isasymA}{\isasymM}{\isasymE}{\isasymT}{\isasymE}{\isasymR}{\isasymI}{\isasymN}{\isasymM}{\isasymM}{\isacharunderscore}{\kern0pt}at{\isacharunderscore}{\kern0pt}pre\ {\isacharcolon}{\kern0pt}{\isacharcolon}{\kern0pt}\isanewline}%
\SNIP{definition:dotBrakeDisk-------------at-pre-1}{%
\ \ {\isachardoublequoteopen}BrakeDisk\ {\isasymRightarrow}\ Integer{\isachardoublequoteclose}\isanewline}%
\SNIP{definition:dotBrakeDisk-------------at-pre-2}{%
\ \ \ \ \ \ \ \ \ \ \ \ \ \ {\isacharparenleft}{\kern0pt}{\isachardoublequoteopen}{\isacharparenleft}{\kern0pt}{\isadigit{1}}{\isacharparenleft}{\kern0pt}{\isacharunderscore}{\kern0pt}{\isacharparenright}{\kern0pt}{\isachardot}{\kern0pt}diameterInMM\isactrlsub B\isactrlsub r\isactrlsub a\isactrlsub k\isactrlsub e\isactrlsub D\isactrlsub i\isactrlsub s\isactrlsub k{\isacharat}{\kern0pt}pre{\isacharparenright}{\kern0pt}{\isachardoublequoteclose}\ {\isadigit{5}}{\isadigit{0}}{\isacharparenright}{\kern0pt}\ \isakeywordTWO{where}\isanewline}%
\SNIP{definition:dotBrakeDisk-------------at-pre-3}{%
\ \ {\isachardoublequoteopen}{\isacharparenleft}{\kern0pt}X{\isacharparenright}{\kern0pt}{\isachardot}{\kern0pt}diameterInMM\isactrlsub B\isactrlsub r\isactrlsub a\isactrlsub k\isactrlsub e\isactrlsub D\isactrlsub i\isactrlsub s\isactrlsub k{\isacharat}{\kern0pt}pre\ {\isasymequiv}\ eval{\isacharunderscore}{\kern0pt}extract\ X\isanewline}%
\SNIP{definition:dotBrakeDisk-------------at-pre-4}{%
\ \ \ \ \ \ \ \ \ \ \ \ \ \ \ \ \ \ \ \ \ \ \ \ {\isacharparenleft}{\kern0pt}deref{\isacharunderscore}{\kern0pt}oid\isactrlsub B\isactrlsub r\isactrlsub a\isactrlsub k\isactrlsub e\isactrlsub D\isactrlsub i\isactrlsub s\isactrlsub k\ pre\isactrlsub s\isactrlsub t\isactrlsub a\isactrlsub t\isactrlsub e\isanewline}%
\SNIP{definition:dotBrakeDisk-------------at-pre-5}{%
\ \ \ \ \ \ \ \ \ \ \ \ \ \ \ \ \ \ \ \ \ \ \ \ \ \ {\isacharparenleft}{\kern0pt}select\isactrlsub B\isactrlsub r\isactrlsub a\isactrlsub k\isactrlsub e\isactrlsub D\isactrlsub i\isactrlsub s\isactrlsub k{\isasymD}{\isasymI}{\isasymA}{\isasymM}{\isasymE}{\isasymT}{\isasymE}{\isasymR}{\isasymI}{\isasymN}{\isasymM}{\isasymM}\ reconst\isactrlsub {\isasymT}\isactrlsub {\isacharunderscore}{\kern0pt}\isactrlsub b\isactrlsub a\isactrlsub s\isactrlsub e{\isacharparenright}{\kern0pt}{\isacharparenright}{\kern0pt}{\isachardoublequoteclose}}%
\SNIP{definition:dotBrakeDisk----------------------at-pre-0}{%
\setisabellecontext{Brake{\isacharunderscore}{\kern0pt}System}%
\isakeywordONE{definition}\isamarkupfalse%
\ dot\isactrlsub B\isactrlsub r\isactrlsub a\isactrlsub k\isactrlsub e\isactrlsub D\isactrlsub i\isactrlsub s\isactrlsub k{\isasymC}{\isasymE}{\isasymN}{\isasymT}{\isasymE}{\isasymR}{\isasymI}{\isasymN}{\isasymG}{\isasymD}{\isasymI}{\isasymA}{\isasymM}{\isasymE}{\isasymT}{\isasymE}{\isasymR}{\isasymI}{\isasymN}{\isasymM}{\isasymM}{\isacharunderscore}{\kern0pt}at{\isacharunderscore}{\kern0pt}pre\ {\isacharcolon}{\kern0pt}{\isacharcolon}{\kern0pt}\isanewline}%
\SNIP{definition:dotBrakeDisk----------------------at-pre-1}{%
\ \ {\isachardoublequoteopen}BrakeDisk\ {\isasymRightarrow}\ Integer{\isachardoublequoteclose}\isanewline}%
\SNIP{definition:dotBrakeDisk----------------------at-pre-2}{%
\ \ \ \ \ \ \ \ \ \ \ \ \ \ {\isacharparenleft}{\kern0pt}{\isachardoublequoteopen}{\isacharparenleft}{\kern0pt}{\isadigit{1}}{\isacharparenleft}{\kern0pt}{\isacharunderscore}{\kern0pt}{\isacharparenright}{\kern0pt}{\isachardot}{\kern0pt}centeringDiameterInMM\isactrlsub B\isactrlsub r\isactrlsub a\isactrlsub k\isactrlsub e\isactrlsub D\isactrlsub i\isactrlsub s\isactrlsub k{\isacharat}{\kern0pt}pre{\isacharparenright}{\kern0pt}{\isachardoublequoteclose}\ {\isadigit{5}}{\isadigit{0}}{\isacharparenright}{\kern0pt}\ \isakeywordTWO{where}\isanewline}%
\SNIP{definition:dotBrakeDisk----------------------at-pre-3}{%
\ \ {\isachardoublequoteopen}{\isacharparenleft}{\kern0pt}X{\isacharparenright}{\kern0pt}{\isachardot}{\kern0pt}centeringDiameterInMM\isactrlsub B\isactrlsub r\isactrlsub a\isactrlsub k\isactrlsub e\isactrlsub D\isactrlsub i\isactrlsub s\isactrlsub k{\isacharat}{\kern0pt}pre\ {\isasymequiv}\ eval{\isacharunderscore}{\kern0pt}extract\ X\isanewline}%
\SNIP{definition:dotBrakeDisk----------------------at-pre-4}{%
\ \ \ \ \ \ \ \ \ \ \ \ \ \ \ \ {\isacharparenleft}{\kern0pt}deref{\isacharunderscore}{\kern0pt}oid\isactrlsub B\isactrlsub r\isactrlsub a\isactrlsub k\isactrlsub e\isactrlsub D\isactrlsub i\isactrlsub s\isactrlsub k\ pre\isactrlsub s\isactrlsub t\isactrlsub a\isactrlsub t\isactrlsub e\isanewline}%
\SNIP{definition:dotBrakeDisk----------------------at-pre-5}{%
\ \ \ \ \ \ \ \ \ \ \ \ \ \ \ \ \ \ {\isacharparenleft}{\kern0pt}select\isactrlsub B\isactrlsub r\isactrlsub a\isactrlsub k\isactrlsub e\isactrlsub D\isactrlsub i\isactrlsub s\isactrlsub k{\isasymC}{\isasymE}{\isasymN}{\isasymT}{\isasymE}{\isasymR}{\isasymI}{\isasymN}{\isasymG}{\isasymD}{\isasymI}{\isasymA}{\isasymM}{\isasymE}{\isasymT}{\isasymE}{\isasymR}{\isasymI}{\isasymN}{\isasymM}{\isasymM}\ reconst\isactrlsub {\isasymT}\isactrlsub {\isacharunderscore}{\kern0pt}\isactrlsub b\isactrlsub a\isactrlsub s\isactrlsub e{\isacharparenright}{\kern0pt}{\isacharparenright}{\kern0pt}{\isachardoublequoteclose}}%
\SNIP{definition:dotBrakeDisk--------------at-pre-0}{%
\setisabellecontext{Brake{\isacharunderscore}{\kern0pt}System}%
\isakeywordONE{definition}\isamarkupfalse%
\ dot\isactrlsub B\isactrlsub r\isactrlsub a\isactrlsub k\isactrlsub e\isactrlsub D\isactrlsub i\isactrlsub s\isactrlsub k{\isasymR}{\isasymI}{\isasymM}{\isasymH}{\isasymO}{\isasymL}{\isasymE}{\isasymN}{\isasymU}{\isasymM}{\isasymB}{\isasymE}{\isasymR}{\isacharunderscore}{\kern0pt}at{\isacharunderscore}{\kern0pt}pre\ {\isacharcolon}{\kern0pt}{\isacharcolon}{\kern0pt}\isanewline}%
\SNIP{definition:dotBrakeDisk--------------at-pre-1}{%
\ \ {\isachardoublequoteopen}BrakeDisk\ {\isasymRightarrow}\ Integer{\isachardoublequoteclose}\isanewline}%
\SNIP{definition:dotBrakeDisk--------------at-pre-2}{%
\ \ \ \ \ \ \ \ \ \ \ \ \ \ {\isacharparenleft}{\kern0pt}{\isachardoublequoteopen}{\isacharparenleft}{\kern0pt}{\isadigit{1}}{\isacharparenleft}{\kern0pt}{\isacharunderscore}{\kern0pt}{\isacharparenright}{\kern0pt}{\isachardot}{\kern0pt}rimHoleNumber\isactrlsub B\isactrlsub r\isactrlsub a\isactrlsub k\isactrlsub e\isactrlsub D\isactrlsub i\isactrlsub s\isactrlsub k{\isacharat}{\kern0pt}pre{\isacharparenright}{\kern0pt}{\isachardoublequoteclose}\ {\isadigit{5}}{\isadigit{0}}{\isacharparenright}{\kern0pt}\ \isakeywordTWO{where}\isanewline}%
\SNIP{definition:dotBrakeDisk--------------at-pre-3}{%
\ \ {\isachardoublequoteopen}{\isacharparenleft}{\kern0pt}X{\isacharparenright}{\kern0pt}{\isachardot}{\kern0pt}rimHoleNumber\isactrlsub B\isactrlsub r\isactrlsub a\isactrlsub k\isactrlsub e\isactrlsub D\isactrlsub i\isactrlsub s\isactrlsub k{\isacharat}{\kern0pt}pre\ {\isasymequiv}\ eval{\isacharunderscore}{\kern0pt}extract\ X\isanewline}%
\SNIP{definition:dotBrakeDisk--------------at-pre-4}{%
\ \ \ \ \ \ \ \ \ \ \ \ \ \ \ \ \ \ \ \ \ \ \ \ {\isacharparenleft}{\kern0pt}deref{\isacharunderscore}{\kern0pt}oid\isactrlsub B\isactrlsub r\isactrlsub a\isactrlsub k\isactrlsub e\isactrlsub D\isactrlsub i\isactrlsub s\isactrlsub k\ pre\isactrlsub s\isactrlsub t\isactrlsub a\isactrlsub t\isactrlsub e\isanewline}%
\SNIP{definition:dotBrakeDisk--------------at-pre-5}{%
\ \ \ \ \ \ \ \ \ \ \ \ \ \ \ \ \ \ \ \ \ \ \ \ \ \ {\isacharparenleft}{\kern0pt}select\isactrlsub B\isactrlsub r\isactrlsub a\isactrlsub k\isactrlsub e\isactrlsub D\isactrlsub i\isactrlsub s\isactrlsub k{\isasymR}{\isasymI}{\isasymM}{\isasymH}{\isasymO}{\isasymL}{\isasymE}{\isasymN}{\isasymU}{\isasymM}{\isasymB}{\isasymE}{\isasymR}\ reconst\isactrlsub {\isasymT}\isactrlsub {\isacharunderscore}{\kern0pt}\isactrlsub b\isactrlsub a\isactrlsub s\isactrlsub e{\isacharparenright}{\kern0pt}{\isacharparenright}{\kern0pt}{\isachardoublequoteclose}}%
\SNIP{definition:dotBrakeDisk----------------------at-pre-0}{%
\setisabellecontext{Brake{\isacharunderscore}{\kern0pt}System}%
\isakeywordONE{definition}\isamarkupfalse%
\ dot\isactrlsub B\isactrlsub r\isactrlsub a\isactrlsub k\isactrlsub e\isactrlsub D\isactrlsub i\isactrlsub s\isactrlsub k{\isasymH}{\isasymO}{\isasymL}{\isasymE}{\isasymA}{\isasymR}{\isasymR}{\isasymA}{\isasymN}{\isasymG}{\isasymE}{\isasymM}{\isasymE}{\isasymN}{\isasymT}{\isasymN}{\isasymU}{\isasymM}{\isasymB}{\isasymE}{\isasymR}{\isacharunderscore}{\kern0pt}at{\isacharunderscore}{\kern0pt}pre\ {\isacharcolon}{\kern0pt}{\isacharcolon}{\kern0pt}\isanewline}%
\SNIP{definition:dotBrakeDisk----------------------at-pre-1}{%
\ \ {\isachardoublequoteopen}BrakeDisk\ {\isasymRightarrow}\ Integer{\isachardoublequoteclose}\isanewline}%
\SNIP{definition:dotBrakeDisk----------------------at-pre-2}{%
\ \ \ \ \ \ \ \ \ \ \ \ \ \ {\isacharparenleft}{\kern0pt}{\isachardoublequoteopen}{\isacharparenleft}{\kern0pt}{\isadigit{1}}{\isacharparenleft}{\kern0pt}{\isacharunderscore}{\kern0pt}{\isacharparenright}{\kern0pt}{\isachardot}{\kern0pt}holeArrangementNumber\isactrlsub B\isactrlsub r\isactrlsub a\isactrlsub k\isactrlsub e\isactrlsub D\isactrlsub i\isactrlsub s\isactrlsub k{\isacharat}{\kern0pt}pre{\isacharparenright}{\kern0pt}{\isachardoublequoteclose}\ {\isadigit{5}}{\isadigit{0}}{\isacharparenright}{\kern0pt}\ \isakeywordTWO{where}\isanewline}%
\SNIP{definition:dotBrakeDisk----------------------at-pre-3}{%
\ \ {\isachardoublequoteopen}{\isacharparenleft}{\kern0pt}X{\isacharparenright}{\kern0pt}{\isachardot}{\kern0pt}holeArrangementNumber\isactrlsub B\isactrlsub r\isactrlsub a\isactrlsub k\isactrlsub e\isactrlsub D\isactrlsub i\isactrlsub s\isactrlsub k{\isacharat}{\kern0pt}pre\ {\isasymequiv}\ eval{\isacharunderscore}{\kern0pt}extract\ X\isanewline}%
\SNIP{definition:dotBrakeDisk----------------------at-pre-4}{%
\ \ \ \ \ \ \ \ \ \ \ \ \ \ \ \ {\isacharparenleft}{\kern0pt}deref{\isacharunderscore}{\kern0pt}oid\isactrlsub B\isactrlsub r\isactrlsub a\isactrlsub k\isactrlsub e\isactrlsub D\isactrlsub i\isactrlsub s\isactrlsub k\ pre\isactrlsub s\isactrlsub t\isactrlsub a\isactrlsub t\isactrlsub e\isanewline}%
\SNIP{definition:dotBrakeDisk----------------------at-pre-5}{%
\ \ \ \ \ \ \ \ \ \ \ \ \ \ \ \ \ \ {\isacharparenleft}{\kern0pt}select\isactrlsub B\isactrlsub r\isactrlsub a\isactrlsub k\isactrlsub e\isactrlsub D\isactrlsub i\isactrlsub s\isactrlsub k{\isasymH}{\isasymO}{\isasymL}{\isasymE}{\isasymA}{\isasymR}{\isasymR}{\isasymA}{\isasymN}{\isasymG}{\isasymE}{\isasymM}{\isasymE}{\isasymN}{\isasymT}{\isasymN}{\isasymU}{\isasymM}{\isasymB}{\isasymE}{\isasymR}\ reconst\isactrlsub {\isasymT}\isactrlsub {\isacharunderscore}{\kern0pt}\isactrlsub b\isactrlsub a\isactrlsub s\isactrlsub e{\isacharparenright}{\kern0pt}{\isacharparenright}{\kern0pt}{\isachardoublequoteclose}}%
\SNIP{definition:dotBrakeDisk-------------------at-pre-0}{%
\setisabellecontext{Brake{\isacharunderscore}{\kern0pt}System}%
\isakeywordONE{definition}\isamarkupfalse%
\ dot\isactrlsub B\isactrlsub r\isactrlsub a\isactrlsub k\isactrlsub e\isactrlsub D\isactrlsub i\isactrlsub s\isactrlsub k{\isasymB}{\isasymO}{\isasymL}{\isasymT}{\isasymH}{\isasymO}{\isasymL}{\isasymE}{\isasymC}{\isasymI}{\isasymR}{\isasymC}{\isasymL}{\isasymE}{\isasymI}{\isasymN}{\isasymM}{\isasymM}{\isacharunderscore}{\kern0pt}at{\isacharunderscore}{\kern0pt}pre\ {\isacharcolon}{\kern0pt}{\isacharcolon}{\kern0pt}\isanewline}%
\SNIP{definition:dotBrakeDisk-------------------at-pre-1}{%
\ \ {\isachardoublequoteopen}BrakeDisk\ {\isasymRightarrow}\ Integer{\isachardoublequoteclose}\isanewline}%
\SNIP{definition:dotBrakeDisk-------------------at-pre-2}{%
\ \ \ \ \ \ \ \ \ \ \ \ \ \ {\isacharparenleft}{\kern0pt}{\isachardoublequoteopen}{\isacharparenleft}{\kern0pt}{\isadigit{1}}{\isacharparenleft}{\kern0pt}{\isacharunderscore}{\kern0pt}{\isacharparenright}{\kern0pt}{\isachardot}{\kern0pt}boltHoleCircleInMM\isactrlsub B\isactrlsub r\isactrlsub a\isactrlsub k\isactrlsub e\isactrlsub D\isactrlsub i\isactrlsub s\isactrlsub k{\isacharat}{\kern0pt}pre{\isacharparenright}{\kern0pt}{\isachardoublequoteclose}\ {\isadigit{5}}{\isadigit{0}}{\isacharparenright}{\kern0pt}\ \isakeywordTWO{where}\isanewline}%
\SNIP{definition:dotBrakeDisk-------------------at-pre-3}{%
\ \ {\isachardoublequoteopen}{\isacharparenleft}{\kern0pt}X{\isacharparenright}{\kern0pt}{\isachardot}{\kern0pt}boltHoleCircleInMM\isactrlsub B\isactrlsub r\isactrlsub a\isactrlsub k\isactrlsub e\isactrlsub D\isactrlsub i\isactrlsub s\isactrlsub k{\isacharat}{\kern0pt}pre\ {\isasymequiv}\ eval{\isacharunderscore}{\kern0pt}extract\ X\isanewline}%
\SNIP{definition:dotBrakeDisk-------------------at-pre-4}{%
\ \ \ \ \ \ \ \ \ \ \ \ \ \ \ \ \ \ \ \ \ \ \ \ {\isacharparenleft}{\kern0pt}deref{\isacharunderscore}{\kern0pt}oid\isactrlsub B\isactrlsub r\isactrlsub a\isactrlsub k\isactrlsub e\isactrlsub D\isactrlsub i\isactrlsub s\isactrlsub k\ pre\isactrlsub s\isactrlsub t\isactrlsub a\isactrlsub t\isactrlsub e\isanewline}%
\SNIP{definition:dotBrakeDisk-------------------at-pre-5}{%
\ \ \ \ \ \ \ \ \ \ \ \ \ \ \ \ \ \ \ \ \ \ \ \ \ \ {\isacharparenleft}{\kern0pt}select\isactrlsub B\isactrlsub r\isactrlsub a\isactrlsub k\isactrlsub e\isactrlsub D\isactrlsub i\isactrlsub s\isactrlsub k{\isasymB}{\isasymO}{\isasymL}{\isasymT}{\isasymH}{\isasymO}{\isasymL}{\isasymE}{\isasymC}{\isasymI}{\isasymR}{\isasymC}{\isasymL}{\isasymE}{\isasymI}{\isasymN}{\isasymM}{\isasymM}\ reconst\isactrlsub {\isasymT}\isactrlsub {\isacharunderscore}{\kern0pt}\isactrlsub b\isactrlsub a\isactrlsub s\isactrlsub e{\isacharparenright}{\kern0pt}{\isacharparenright}{\kern0pt}{\isachardoublequoteclose}}%
\SNIP{definition:dotBrakeDisk-----------------------at-pre-0}{%
\setisabellecontext{Brake{\isacharunderscore}{\kern0pt}System}%
\isakeywordONE{definition}\isamarkupfalse%
\ dot\isactrlsub B\isactrlsub r\isactrlsub a\isactrlsub k\isactrlsub e\isactrlsub D\isactrlsub i\isactrlsub s\isactrlsub k{\isasymB}{\isasymR}{\isasymA}{\isasymK}{\isasymE}{\isasymD}{\isasymI}{\isasymS}{\isasymK}{\isasymT}{\isasymH}{\isasymI}{\isasymC}{\isasymK}{\isasymN}{\isasymE}{\isasymS}{\isasymS}{\isasymI}{\isasymN}{\isasymM}{\isasymM}{\isacharunderscore}{\kern0pt}at{\isacharunderscore}{\kern0pt}pre\ {\isacharcolon}{\kern0pt}{\isacharcolon}{\kern0pt}\isanewline}%
\SNIP{definition:dotBrakeDisk-----------------------at-pre-1}{%
\ \ {\isachardoublequoteopen}BrakeDisk\ {\isasymRightarrow}\ Integer{\isachardoublequoteclose}\isanewline}%
\SNIP{definition:dotBrakeDisk-----------------------at-pre-2}{%
\ \ \ \ \ \ \ \ \ \ \ \ \ \ {\isacharparenleft}{\kern0pt}{\isachardoublequoteopen}{\isacharparenleft}{\kern0pt}{\isadigit{1}}{\isacharparenleft}{\kern0pt}{\isacharunderscore}{\kern0pt}{\isacharparenright}{\kern0pt}{\isachardot}{\kern0pt}brakeDiskThicknessInMM\isactrlsub B\isactrlsub r\isactrlsub a\isactrlsub k\isactrlsub e\isactrlsub D\isactrlsub i\isactrlsub s\isactrlsub k{\isacharat}{\kern0pt}pre{\isacharparenright}{\kern0pt}{\isachardoublequoteclose}\ {\isadigit{5}}{\isadigit{0}}{\isacharparenright}{\kern0pt}\ \isakeywordTWO{where}\isanewline}%
\SNIP{definition:dotBrakeDisk-----------------------at-pre-3}{%
\ \ {\isachardoublequoteopen}{\isacharparenleft}{\kern0pt}X{\isacharparenright}{\kern0pt}{\isachardot}{\kern0pt}brakeDiskThicknessInMM\isactrlsub B\isactrlsub r\isactrlsub a\isactrlsub k\isactrlsub e\isactrlsub D\isactrlsub i\isactrlsub s\isactrlsub k{\isacharat}{\kern0pt}pre\ {\isasymequiv}\ eval{\isacharunderscore}{\kern0pt}extract\ X\isanewline}%
\SNIP{definition:dotBrakeDisk-----------------------at-pre-4}{%
\ \ \ \ \ \ \ \ \ \ \ \ \ \ \ \ {\isacharparenleft}{\kern0pt}deref{\isacharunderscore}{\kern0pt}oid\isactrlsub B\isactrlsub r\isactrlsub a\isactrlsub k\isactrlsub e\isactrlsub D\isactrlsub i\isactrlsub s\isactrlsub k\ pre\isactrlsub s\isactrlsub t\isactrlsub a\isactrlsub t\isactrlsub e\isanewline}%
\SNIP{definition:dotBrakeDisk-----------------------at-pre-5}{%
\ \ \ \ \ \ \ \ \ \ \ \ \ \ \ \ \ \ {\isacharparenleft}{\kern0pt}select\isactrlsub B\isactrlsub r\isactrlsub a\isactrlsub k\isactrlsub e\isactrlsub D\isactrlsub i\isactrlsub s\isactrlsub k{\isasymB}{\isasymR}{\isasymA}{\isasymK}{\isasymE}{\isasymD}{\isasymI}{\isasymS}{\isasymK}{\isasymT}{\isasymH}{\isasymI}{\isasymC}{\isasymK}{\isasymN}{\isasymE}{\isasymS}{\isasymS}{\isasymI}{\isasymN}{\isasymM}{\isasymM}\ reconst\isactrlsub {\isasymT}\isactrlsub {\isacharunderscore}{\kern0pt}\isactrlsub b\isactrlsub a\isactrlsub s\isactrlsub e{\isacharparenright}{\kern0pt}{\isacharparenright}{\kern0pt}{\isachardoublequoteclose}}%
\SNIP{definition:dotBrakeDisk---------------------at-pre-0}{%
\setisabellecontext{Brake{\isacharunderscore}{\kern0pt}System}%
\isakeywordONE{definition}\isamarkupfalse%
\ dot\isactrlsub B\isactrlsub r\isactrlsub a\isactrlsub k\isactrlsub e\isactrlsub D\isactrlsub i\isactrlsub s\isactrlsub k{\isasymM}{\isasymI}{\isasymN}{\isasymI}{\isasymM}{\isasymU}{\isasymM}{\isasymT}{\isasymH}{\isasymI}{\isasymC}{\isasymK}{\isasymN}{\isasymE}{\isasymS}{\isasymS}{\isasymI}{\isasymN}{\isasymM}{\isasymM}{\isacharunderscore}{\kern0pt}at{\isacharunderscore}{\kern0pt}pre\ {\isacharcolon}{\kern0pt}{\isacharcolon}{\kern0pt}\isanewline}%
\SNIP{definition:dotBrakeDisk---------------------at-pre-1}{%
\ \ {\isachardoublequoteopen}BrakeDisk\ {\isasymRightarrow}\ Integer{\isachardoublequoteclose}\isanewline}%
\SNIP{definition:dotBrakeDisk---------------------at-pre-2}{%
\ \ \ \ \ \ \ \ \ \ \ \ \ \ {\isacharparenleft}{\kern0pt}{\isachardoublequoteopen}{\isacharparenleft}{\kern0pt}{\isadigit{1}}{\isacharparenleft}{\kern0pt}{\isacharunderscore}{\kern0pt}{\isacharparenright}{\kern0pt}{\isachardot}{\kern0pt}minimumThicknessInMM\isactrlsub B\isactrlsub r\isactrlsub a\isactrlsub k\isactrlsub e\isactrlsub D\isactrlsub i\isactrlsub s\isactrlsub k{\isacharat}{\kern0pt}pre{\isacharparenright}{\kern0pt}{\isachardoublequoteclose}\ {\isadigit{5}}{\isadigit{0}}{\isacharparenright}{\kern0pt}\ \isakeywordTWO{where}\isanewline}%
\SNIP{definition:dotBrakeDisk---------------------at-pre-3}{%
\ \ {\isachardoublequoteopen}{\isacharparenleft}{\kern0pt}X{\isacharparenright}{\kern0pt}{\isachardot}{\kern0pt}minimumThicknessInMM\isactrlsub B\isactrlsub r\isactrlsub a\isactrlsub k\isactrlsub e\isactrlsub D\isactrlsub i\isactrlsub s\isactrlsub k{\isacharat}{\kern0pt}pre\ {\isasymequiv}\ eval{\isacharunderscore}{\kern0pt}extract\ X\isanewline}%
\SNIP{definition:dotBrakeDisk---------------------at-pre-4}{%
\ \ \ \ \ \ \ \ \ \ \ \ \ \ \ \ {\isacharparenleft}{\kern0pt}deref{\isacharunderscore}{\kern0pt}oid\isactrlsub B\isactrlsub r\isactrlsub a\isactrlsub k\isactrlsub e\isactrlsub D\isactrlsub i\isactrlsub s\isactrlsub k\ pre\isactrlsub s\isactrlsub t\isactrlsub a\isactrlsub t\isactrlsub e\isanewline}%
\SNIP{definition:dotBrakeDisk---------------------at-pre-5}{%
\ \ \ \ \ \ \ \ \ \ \ \ \ \ \ \ \ \ {\isacharparenleft}{\kern0pt}select\isactrlsub B\isactrlsub r\isactrlsub a\isactrlsub k\isactrlsub e\isactrlsub D\isactrlsub i\isactrlsub s\isactrlsub k{\isasymM}{\isasymI}{\isasymN}{\isasymI}{\isasymM}{\isasymU}{\isasymM}{\isasymT}{\isasymH}{\isasymI}{\isasymC}{\isasymK}{\isasymN}{\isasymE}{\isasymS}{\isasymS}{\isasymI}{\isasymN}{\isasymM}{\isasymM}\ reconst\isactrlsub {\isasymT}\isactrlsub {\isacharunderscore}{\kern0pt}\isactrlsub b\isactrlsub a\isactrlsub s\isactrlsub e{\isacharparenright}{\kern0pt}{\isacharparenright}{\kern0pt}{\isachardoublequoteclose}}%
\SNIP{definition:dotBrakeDisk-----------at-pre-0}{%
\setisabellecontext{Brake{\isacharunderscore}{\kern0pt}System}%
\isakeywordONE{definition}\isamarkupfalse%
\ dot\isactrlsub B\isactrlsub r\isactrlsub a\isactrlsub k\isactrlsub e\isactrlsub D\isactrlsub i\isactrlsub s\isactrlsub k{\isasymV}{\isasymE}{\isasymN}{\isasymT}{\isasymI}{\isasymL}{\isasymA}{\isasymT}{\isasymE}{\isasymD}{\isacharunderscore}{\kern0pt}at{\isacharunderscore}{\kern0pt}pre\ {\isacharcolon}{\kern0pt}{\isacharcolon}{\kern0pt}\isanewline}%
\SNIP{definition:dotBrakeDisk-----------at-pre-1}{%
\ \ {\isachardoublequoteopen}BrakeDisk\ {\isasymRightarrow}\ Boolean{\isachardoublequoteclose}\isanewline}%
\SNIP{definition:dotBrakeDisk-----------at-pre-2}{%
\ \ \ \ \ \ \ \ \ \ \ \ \ \ {\isacharparenleft}{\kern0pt}{\isachardoublequoteopen}{\isacharparenleft}{\kern0pt}{\isadigit{1}}{\isacharparenleft}{\kern0pt}{\isacharunderscore}{\kern0pt}{\isacharparenright}{\kern0pt}{\isachardot}{\kern0pt}ventilated\isactrlsub B\isactrlsub r\isactrlsub a\isactrlsub k\isactrlsub e\isactrlsub D\isactrlsub i\isactrlsub s\isactrlsub k{\isacharat}{\kern0pt}pre{\isacharparenright}{\kern0pt}{\isachardoublequoteclose}\ {\isadigit{5}}{\isadigit{0}}{\isacharparenright}{\kern0pt}\ \isakeywordTWO{where}\isanewline}%
\SNIP{definition:dotBrakeDisk-----------at-pre-3}{%
\ \ {\isachardoublequoteopen}{\isacharparenleft}{\kern0pt}X{\isacharparenright}{\kern0pt}{\isachardot}{\kern0pt}ventilated\isactrlsub B\isactrlsub r\isactrlsub a\isactrlsub k\isactrlsub e\isactrlsub D\isactrlsub i\isactrlsub s\isactrlsub k{\isacharat}{\kern0pt}pre\ {\isasymequiv}\ eval{\isacharunderscore}{\kern0pt}extract\ X\isanewline}%
\SNIP{definition:dotBrakeDisk-----------at-pre-4}{%
\ \ \ \ \ \ \ \ \ \ \ \ \ \ \ \ \ \ \ \ \ \ \ \ {\isacharparenleft}{\kern0pt}deref{\isacharunderscore}{\kern0pt}oid\isactrlsub B\isactrlsub r\isactrlsub a\isactrlsub k\isactrlsub e\isactrlsub D\isactrlsub i\isactrlsub s\isactrlsub k\ pre\isactrlsub s\isactrlsub t\isactrlsub a\isactrlsub t\isactrlsub e\isanewline}%
\SNIP{definition:dotBrakeDisk-----------at-pre-5}{%
\ \ \ \ \ \ \ \ \ \ \ \ \ \ \ \ \ \ \ \ \ \ \ \ \ \ {\isacharparenleft}{\kern0pt}select\isactrlsub B\isactrlsub r\isactrlsub a\isactrlsub k\isactrlsub e\isactrlsub D\isactrlsub i\isactrlsub s\isactrlsub k{\isasymV}{\isasymE}{\isasymN}{\isasymT}{\isasymI}{\isasymL}{\isasymA}{\isasymT}{\isasymE}{\isasymD}\ reconst\isactrlsub {\isasymT}\isactrlsub {\isacharunderscore}{\kern0pt}\isactrlsub b\isactrlsub a\isactrlsub s\isactrlsub e{\isacharparenright}{\kern0pt}{\isacharparenright}{\kern0pt}{\isachardoublequoteclose}}%
\SNIP{definition:dotBrakePad------------------0}{%
\setisabellecontext{Brake{\isacharunderscore}{\kern0pt}System}%
\isakeywordONE{definition}\isamarkupfalse%
\ dot\isactrlsub B\isactrlsub r\isactrlsub a\isactrlsub k\isactrlsub e\isactrlsub P\isactrlsub a\isactrlsub d{\isasymS}{\isasymP}{\isasymE}{\isasymC}{\isasymI}{\isasymF}{\isasymI}{\isasymC}{\isasymA}{\isasymT}{\isasymI}{\isasymO}{\isasymN}{\isasymT}{\isasymY}{\isasymP}{\isasymE}\ {\isacharcolon}{\kern0pt}{\isacharcolon}{\kern0pt}\isanewline}%
\SNIP{definition:dotBrakePad------------------1}{%
\ \ {\isachardoublequoteopen}BrakePad\ {\isasymRightarrow}\ String{\isachardoublequoteclose}\isanewline}%
\SNIP{definition:dotBrakePad------------------2}{%
\ \ \ \ \ \ \ \ \ \ \ \ \ \ {\isacharparenleft}{\kern0pt}{\isachardoublequoteopen}{\isacharparenleft}{\kern0pt}{\isadigit{1}}{\isacharparenleft}{\kern0pt}{\isacharunderscore}{\kern0pt}{\isacharparenright}{\kern0pt}{\isachardot}{\kern0pt}specificationType\isactrlsub B\isactrlsub r\isactrlsub a\isactrlsub k\isactrlsub e\isactrlsub P\isactrlsub a\isactrlsub d{\isacharparenright}{\kern0pt}{\isachardoublequoteclose}\ {\isadigit{5}}{\isadigit{0}}{\isacharparenright}{\kern0pt}\ \isakeywordTWO{where}\isanewline}%
\SNIP{definition:dotBrakePad------------------3}{%
\ \ {\isachardoublequoteopen}{\isacharparenleft}{\kern0pt}X{\isacharparenright}{\kern0pt}{\isachardot}{\kern0pt}specificationType\isactrlsub B\isactrlsub r\isactrlsub a\isactrlsub k\isactrlsub e\isactrlsub P\isactrlsub a\isactrlsub d\ {\isasymequiv}\ eval{\isacharunderscore}{\kern0pt}extract\ X\isanewline}%
\SNIP{definition:dotBrakePad------------------4}{%
\ \ \ \ \ \ \ \ \ \ \ \ \ \ \ \ \ \ \ \ \ \ \ \ {\isacharparenleft}{\kern0pt}deref{\isacharunderscore}{\kern0pt}oid\isactrlsub B\isactrlsub r\isactrlsub a\isactrlsub k\isactrlsub e\isactrlsub P\isactrlsub a\isactrlsub d\ post\isactrlsub s\isactrlsub t\isactrlsub a\isactrlsub t\isactrlsub e\isanewline}%
\SNIP{definition:dotBrakePad------------------5}{%
\ \ \ \ \ \ \ \ \ \ \ \ \ \ \ \ \ \ \ \ \ \ \ \ \ \ {\isacharparenleft}{\kern0pt}select\isactrlsub B\isactrlsub r\isactrlsub a\isactrlsub k\isactrlsub e\isactrlsub P\isactrlsub a\isactrlsub d{\isasymS}{\isasymP}{\isasymE}{\isasymC}{\isasymI}{\isasymF}{\isasymI}{\isasymC}{\isasymA}{\isasymT}{\isasymI}{\isasymO}{\isasymN}{\isasymT}{\isasymY}{\isasymP}{\isasymE}\ reconst\isactrlsub {\isasymT}\isactrlsub {\isacharunderscore}{\kern0pt}\isactrlsub b\isactrlsub a\isactrlsub s\isactrlsub e{\isacharparenright}{\kern0pt}{\isacharparenright}{\kern0pt}{\isachardoublequoteclose}}%
\SNIP{definition:dotBrakePad-----------0}{%
\setisabellecontext{Brake{\isacharunderscore}{\kern0pt}System}%
\isakeywordONE{definition}\isamarkupfalse%
\ dot\isactrlsub B\isactrlsub r\isactrlsub a\isactrlsub k\isactrlsub e\isactrlsub P\isactrlsub a\isactrlsub d{\isasymO}{\isasymE}{\isasymM}{\isacharunderscore}{\kern0pt}{\isasymN}{\isasymU}{\isasymM}{\isasymB}{\isasymE}{\isasymR}\ {\isacharcolon}{\kern0pt}{\isacharcolon}{\kern0pt}\isanewline}%
\SNIP{definition:dotBrakePad-----------1}{%
\ \ {\isachardoublequoteopen}BrakePad\ {\isasymRightarrow}\ Integer{\isachardoublequoteclose}\isanewline}%
\SNIP{definition:dotBrakePad-----------2}{%
\ \ \ \ \ \ \ \ \ \ \ \ \ \ {\isacharparenleft}{\kern0pt}{\isachardoublequoteopen}{\isacharparenleft}{\kern0pt}{\isadigit{1}}{\isacharparenleft}{\kern0pt}{\isacharunderscore}{\kern0pt}{\isacharparenright}{\kern0pt}{\isachardot}{\kern0pt}OEM{\isacharprime}{\kern0pt}{\isacharunderscore}{\kern0pt}number\isactrlsub B\isactrlsub r\isactrlsub a\isactrlsub k\isactrlsub e\isactrlsub P\isactrlsub a\isactrlsub d{\isacharparenright}{\kern0pt}{\isachardoublequoteclose}\ {\isadigit{5}}{\isadigit{0}}{\isacharparenright}{\kern0pt}\ \isakeywordTWO{where}\isanewline}%
\SNIP{definition:dotBrakePad-----------3}{%
\ \ {\isachardoublequoteopen}{\isacharparenleft}{\kern0pt}X{\isacharparenright}{\kern0pt}{\isachardot}{\kern0pt}OEM{\isacharunderscore}{\kern0pt}number\isactrlsub B\isactrlsub r\isactrlsub a\isactrlsub k\isactrlsub e\isactrlsub P\isactrlsub a\isactrlsub d\ {\isasymequiv}\ eval{\isacharunderscore}{\kern0pt}extract\ X\isanewline}%
\SNIP{definition:dotBrakePad-----------4}{%
\ \ \ \ \ \ \ \ \ \ \ \ \ \ \ \ \ \ \ \ \ \ \ \ {\isacharparenleft}{\kern0pt}deref{\isacharunderscore}{\kern0pt}oid\isactrlsub B\isactrlsub r\isactrlsub a\isactrlsub k\isactrlsub e\isactrlsub P\isactrlsub a\isactrlsub d\ post\isactrlsub s\isactrlsub t\isactrlsub a\isactrlsub t\isactrlsub e\isanewline}%
\SNIP{definition:dotBrakePad-----------5}{%
\ \ \ \ \ \ \ \ \ \ \ \ \ \ \ \ \ \ \ \ \ \ \ \ \ \ {\isacharparenleft}{\kern0pt}select\isactrlsub B\isactrlsub r\isactrlsub a\isactrlsub k\isactrlsub e\isactrlsub P\isactrlsub a\isactrlsub d{\isasymO}{\isasymE}{\isasymM}{\isacharunderscore}{\kern0pt}{\isasymN}{\isasymU}{\isasymM}{\isasymB}{\isasymE}{\isasymR}\ reconst\isactrlsub {\isasymT}\isactrlsub {\isacharunderscore}{\kern0pt}\isactrlsub b\isactrlsub a\isactrlsub s\isactrlsub e{\isacharparenright}{\kern0pt}{\isacharparenright}{\kern0pt}{\isachardoublequoteclose}}%
\SNIP{definition:dotBrakePad----------------0}{%
\setisabellecontext{Brake{\isacharunderscore}{\kern0pt}System}%
\isakeywordONE{definition}\isamarkupfalse%
\ dot\isactrlsub B\isactrlsub r\isactrlsub a\isactrlsub k\isactrlsub e\isactrlsub P\isactrlsub a\isactrlsub d{\isasymF}{\isasymI}{\isasymT}{\isasymT}{\isasymI}{\isasymN}{\isasymG}{\isasymP}{\isasymO}{\isasymS}{\isasymI}{\isasymT}{\isasymI}{\isasymO}{\isasymN}\ {\isacharcolon}{\kern0pt}{\isacharcolon}{\kern0pt}\isanewline}%
\SNIP{definition:dotBrakePad----------------1}{%
\ \ {\isachardoublequoteopen}BrakePad\ {\isasymRightarrow}\ String{\isachardoublequoteclose}\isanewline}%
\SNIP{definition:dotBrakePad----------------2}{%
\ \ \ \ \ \ \ \ \ \ \ \ \ \ {\isacharparenleft}{\kern0pt}{\isachardoublequoteopen}{\isacharparenleft}{\kern0pt}{\isadigit{1}}{\isacharparenleft}{\kern0pt}{\isacharunderscore}{\kern0pt}{\isacharparenright}{\kern0pt}{\isachardot}{\kern0pt}fittingPosition\isactrlsub B\isactrlsub r\isactrlsub a\isactrlsub k\isactrlsub e\isactrlsub P\isactrlsub a\isactrlsub d{\isacharparenright}{\kern0pt}{\isachardoublequoteclose}\ {\isadigit{5}}{\isadigit{0}}{\isacharparenright}{\kern0pt}\ \isakeywordTWO{where}\isanewline}%
\SNIP{definition:dotBrakePad----------------3}{%
\ \ {\isachardoublequoteopen}{\isacharparenleft}{\kern0pt}X{\isacharparenright}{\kern0pt}{\isachardot}{\kern0pt}fittingPosition\isactrlsub B\isactrlsub r\isactrlsub a\isactrlsub k\isactrlsub e\isactrlsub P\isactrlsub a\isactrlsub d\ {\isasymequiv}\ eval{\isacharunderscore}{\kern0pt}extract\ X\isanewline}%
\SNIP{definition:dotBrakePad----------------4}{%
\ \ \ \ \ \ \ \ \ \ \ \ \ \ \ \ \ \ \ \ \ \ \ \ {\isacharparenleft}{\kern0pt}deref{\isacharunderscore}{\kern0pt}oid\isactrlsub B\isactrlsub r\isactrlsub a\isactrlsub k\isactrlsub e\isactrlsub P\isactrlsub a\isactrlsub d\ post\isactrlsub s\isactrlsub t\isactrlsub a\isactrlsub t\isactrlsub e\isanewline}%
\SNIP{definition:dotBrakePad----------------5}{%
\ \ \ \ \ \ \ \ \ \ \ \ \ \ \ \ \ \ \ \ \ \ \ \ \ \ {\isacharparenleft}{\kern0pt}select\isactrlsub B\isactrlsub r\isactrlsub a\isactrlsub k\isactrlsub e\isactrlsub P\isactrlsub a\isactrlsub d{\isasymF}{\isasymI}{\isasymT}{\isasymT}{\isasymI}{\isasymN}{\isasymG}{\isasymP}{\isasymO}{\isasymS}{\isasymI}{\isasymT}{\isasymI}{\isasymO}{\isasymN}\ reconst\isactrlsub {\isasymT}\isactrlsub {\isacharunderscore}{\kern0pt}\isactrlsub b\isactrlsub a\isactrlsub s\isactrlsub e{\isacharparenright}{\kern0pt}{\isacharparenright}{\kern0pt}{\isachardoublequoteclose}}%
\SNIP{definition:dotBrakePad---0}{%
\setisabellecontext{Brake{\isacharunderscore}{\kern0pt}System}%
\isakeywordONE{definition}\isamarkupfalse%
\ dot\isactrlsub B\isactrlsub r\isactrlsub a\isactrlsub k\isactrlsub e\isactrlsub P\isactrlsub a\isactrlsub d{\isasymI}{\isasymD}\ {\isacharcolon}{\kern0pt}{\isacharcolon}{\kern0pt}\ {\isachardoublequoteopen}BrakePad\ {\isasymRightarrow}\ String{\isachardoublequoteclose}\isanewline}%
\SNIP{definition:dotBrakePad---1}{%
\ \ \ \ \ \ \ \ \ \ \ \ \ \ {\isacharparenleft}{\kern0pt}{\isachardoublequoteopen}{\isacharparenleft}{\kern0pt}{\isadigit{1}}{\isacharparenleft}{\kern0pt}{\isacharunderscore}{\kern0pt}{\isacharparenright}{\kern0pt}{\isachardot}{\kern0pt}id\isactrlsub B\isactrlsub r\isactrlsub a\isactrlsub k\isactrlsub e\isactrlsub P\isactrlsub a\isactrlsub d{\isacharparenright}{\kern0pt}{\isachardoublequoteclose}\ {\isadigit{5}}{\isadigit{0}}{\isacharparenright}{\kern0pt}\ \isakeywordTWO{where}\isanewline}%
\SNIP{definition:dotBrakePad---2}{%
\ \ {\isachardoublequoteopen}{\isacharparenleft}{\kern0pt}X{\isacharparenright}{\kern0pt}{\isachardot}{\kern0pt}id\isactrlsub B\isactrlsub r\isactrlsub a\isactrlsub k\isactrlsub e\isactrlsub P\isactrlsub a\isactrlsub d\ {\isasymequiv}\ eval{\isacharunderscore}{\kern0pt}extract\ X\isanewline}%
\SNIP{definition:dotBrakePad---3}{%
\ \ \ \ \ \ \ \ \ \ \ \ \ \ \ \ \ \ \ \ \ \ \ \ {\isacharparenleft}{\kern0pt}deref{\isacharunderscore}{\kern0pt}oid\isactrlsub B\isactrlsub r\isactrlsub a\isactrlsub k\isactrlsub e\isactrlsub P\isactrlsub a\isactrlsub d\ post\isactrlsub s\isactrlsub t\isactrlsub a\isactrlsub t\isactrlsub e\isanewline}%
\SNIP{definition:dotBrakePad---4}{%
\ \ \ \ \ \ \ \ \ \ \ \ \ \ \ \ \ \ \ \ \ \ \ \ \ \ {\isacharparenleft}{\kern0pt}select\isactrlsub B\isactrlsub r\isactrlsub a\isactrlsub k\isactrlsub e\isactrlsub P\isactrlsub a\isactrlsub d{\isasymI}{\isasymD}\ reconst\isactrlsub {\isasymT}\isactrlsub {\isacharunderscore}{\kern0pt}\isactrlsub b\isactrlsub a\isactrlsub s\isactrlsub e{\isacharparenright}{\kern0pt}{\isacharparenright}{\kern0pt}{\isachardoublequoteclose}}%
\SNIP{definition:dotBrakePad------------0}{%
\setisabellecontext{Brake{\isacharunderscore}{\kern0pt}System}%
\isakeywordONE{definition}\isamarkupfalse%
\ dot\isactrlsub B\isactrlsub r\isactrlsub a\isactrlsub k\isactrlsub e\isactrlsub P\isactrlsub a\isactrlsub d{\isasymW}{\isasymE}{\isasymA}{\isasymR}{\isasymW}{\isasymA}{\isasymR}{\isasymN}{\isasymI}{\isasymN}{\isasymG}\ {\isacharcolon}{\kern0pt}{\isacharcolon}{\kern0pt}\isanewline}%
\SNIP{definition:dotBrakePad------------1}{%
\ \ {\isachardoublequoteopen}BrakePad\ {\isasymRightarrow}\ Boolean{\isachardoublequoteclose}\isanewline}%
\SNIP{definition:dotBrakePad------------2}{%
\ \ \ \ \ \ \ \ \ \ \ \ \ \ {\isacharparenleft}{\kern0pt}{\isachardoublequoteopen}{\isacharparenleft}{\kern0pt}{\isadigit{1}}{\isacharparenleft}{\kern0pt}{\isacharunderscore}{\kern0pt}{\isacharparenright}{\kern0pt}{\isachardot}{\kern0pt}wearWarning\isactrlsub B\isactrlsub r\isactrlsub a\isactrlsub k\isactrlsub e\isactrlsub P\isactrlsub a\isactrlsub d{\isacharparenright}{\kern0pt}{\isachardoublequoteclose}\ {\isadigit{5}}{\isadigit{0}}{\isacharparenright}{\kern0pt}\ \isakeywordTWO{where}\isanewline}%
\SNIP{definition:dotBrakePad------------3}{%
\ \ {\isachardoublequoteopen}{\isacharparenleft}{\kern0pt}X{\isacharparenright}{\kern0pt}{\isachardot}{\kern0pt}wearWarning\isactrlsub B\isactrlsub r\isactrlsub a\isactrlsub k\isactrlsub e\isactrlsub P\isactrlsub a\isactrlsub d\ {\isasymequiv}\ eval{\isacharunderscore}{\kern0pt}extract\ X\isanewline}%
\SNIP{definition:dotBrakePad------------4}{%
\ \ \ \ \ \ \ \ \ \ \ \ \ \ \ \ \ \ \ \ \ \ \ \ {\isacharparenleft}{\kern0pt}deref{\isacharunderscore}{\kern0pt}oid\isactrlsub B\isactrlsub r\isactrlsub a\isactrlsub k\isactrlsub e\isactrlsub P\isactrlsub a\isactrlsub d\ post\isactrlsub s\isactrlsub t\isactrlsub a\isactrlsub t\isactrlsub e\isanewline}%
\SNIP{definition:dotBrakePad------------5}{%
\ \ \ \ \ \ \ \ \ \ \ \ \ \ \ \ \ \ \ \ \ \ \ \ \ \ {\isacharparenleft}{\kern0pt}select\isactrlsub B\isactrlsub r\isactrlsub a\isactrlsub k\isactrlsub e\isactrlsub P\isactrlsub a\isactrlsub d{\isasymW}{\isasymE}{\isasymA}{\isasymR}{\isasymW}{\isasymA}{\isasymR}{\isasymN}{\isasymI}{\isasymN}{\isasymG}\ reconst\isactrlsub {\isasymT}\isactrlsub {\isacharunderscore}{\kern0pt}\isactrlsub b\isactrlsub a\isactrlsub s\isactrlsub e{\isacharparenright}{\kern0pt}{\isacharparenright}{\kern0pt}{\isachardoublequoteclose}}%
\SNIP{definition:dotBrakePad-----------0}{%
\setisabellecontext{Brake{\isacharunderscore}{\kern0pt}System}%
\isakeywordONE{definition}\isamarkupfalse%
\ dot\isactrlsub B\isactrlsub r\isactrlsub a\isactrlsub k\isactrlsub e\isactrlsub P\isactrlsub a\isactrlsub d{\isasymH}{\isasymE}{\isasymI}{\isasymG}{\isasymH}{\isasymT}{\isasymI}{\isasymN}{\isasymM}{\isasymM}\ {\isacharcolon}{\kern0pt}{\isacharcolon}{\kern0pt}\isanewline}%
\SNIP{definition:dotBrakePad-----------1}{%
\ \ {\isachardoublequoteopen}BrakePad\ {\isasymRightarrow}\ Integer{\isachardoublequoteclose}\isanewline}%
\SNIP{definition:dotBrakePad-----------2}{%
\ \ \ \ \ \ \ \ \ \ \ \ \ \ {\isacharparenleft}{\kern0pt}{\isachardoublequoteopen}{\isacharparenleft}{\kern0pt}{\isadigit{1}}{\isacharparenleft}{\kern0pt}{\isacharunderscore}{\kern0pt}{\isacharparenright}{\kern0pt}{\isachardot}{\kern0pt}heightInMM\isactrlsub B\isactrlsub r\isactrlsub a\isactrlsub k\isactrlsub e\isactrlsub P\isactrlsub a\isactrlsub d{\isacharparenright}{\kern0pt}{\isachardoublequoteclose}\ {\isadigit{5}}{\isadigit{0}}{\isacharparenright}{\kern0pt}\ \isakeywordTWO{where}\isanewline}%
\SNIP{definition:dotBrakePad-----------3}{%
\ \ {\isachardoublequoteopen}{\isacharparenleft}{\kern0pt}X{\isacharparenright}{\kern0pt}{\isachardot}{\kern0pt}heightInMM\isactrlsub B\isactrlsub r\isactrlsub a\isactrlsub k\isactrlsub e\isactrlsub P\isactrlsub a\isactrlsub d\ {\isasymequiv}\ eval{\isacharunderscore}{\kern0pt}extract\ X\isanewline}%
\SNIP{definition:dotBrakePad-----------4}{%
\ \ \ \ \ \ \ \ \ \ \ \ \ \ \ \ \ \ \ \ \ \ \ \ {\isacharparenleft}{\kern0pt}deref{\isacharunderscore}{\kern0pt}oid\isactrlsub B\isactrlsub r\isactrlsub a\isactrlsub k\isactrlsub e\isactrlsub P\isactrlsub a\isactrlsub d\ post\isactrlsub s\isactrlsub t\isactrlsub a\isactrlsub t\isactrlsub e\isanewline}%
\SNIP{definition:dotBrakePad-----------5}{%
\ \ \ \ \ \ \ \ \ \ \ \ \ \ \ \ \ \ \ \ \ \ \ \ \ \ {\isacharparenleft}{\kern0pt}select\isactrlsub B\isactrlsub r\isactrlsub a\isactrlsub k\isactrlsub e\isactrlsub P\isactrlsub a\isactrlsub d{\isasymH}{\isasymE}{\isasymI}{\isasymG}{\isasymH}{\isasymT}{\isasymI}{\isasymN}{\isasymM}{\isasymM}\ reconst\isactrlsub {\isasymT}\isactrlsub {\isacharunderscore}{\kern0pt}\isactrlsub b\isactrlsub a\isactrlsub s\isactrlsub e{\isacharparenright}{\kern0pt}{\isacharparenright}{\kern0pt}{\isachardoublequoteclose}}%
\SNIP{definition:dotBrakePad-----------0}{%
\setisabellecontext{Brake{\isacharunderscore}{\kern0pt}System}%
\isakeywordONE{definition}\isamarkupfalse%
\ dot\isactrlsub B\isactrlsub r\isactrlsub a\isactrlsub k\isactrlsub e\isactrlsub P\isactrlsub a\isactrlsub d{\isasymW}{\isasymI}{\isasymD}{\isasymT}{\isasymH}{\isasymT}{\isasymI}{\isasymN}{\isasymM}{\isasymM}\ {\isacharcolon}{\kern0pt}{\isacharcolon}{\kern0pt}\isanewline}%
\SNIP{definition:dotBrakePad-----------1}{%
\ \ {\isachardoublequoteopen}BrakePad\ {\isasymRightarrow}\ Integer{\isachardoublequoteclose}\isanewline}%
\SNIP{definition:dotBrakePad-----------2}{%
\ \ \ \ \ \ \ \ \ \ \ \ \ \ {\isacharparenleft}{\kern0pt}{\isachardoublequoteopen}{\isacharparenleft}{\kern0pt}{\isadigit{1}}{\isacharparenleft}{\kern0pt}{\isacharunderscore}{\kern0pt}{\isacharparenright}{\kern0pt}{\isachardot}{\kern0pt}widthInMM\isactrlsub B\isactrlsub r\isactrlsub a\isactrlsub k\isactrlsub e\isactrlsub P\isactrlsub a\isactrlsub d{\isacharparenright}{\kern0pt}{\isachardoublequoteclose}\ {\isadigit{5}}{\isadigit{0}}{\isacharparenright}{\kern0pt}\ \isakeywordTWO{where}\isanewline}%
\SNIP{definition:dotBrakePad-----------3}{%
\ \ {\isachardoublequoteopen}{\isacharparenleft}{\kern0pt}X{\isacharparenright}{\kern0pt}{\isachardot}{\kern0pt}widthInMM\isactrlsub B\isactrlsub r\isactrlsub a\isactrlsub k\isactrlsub e\isactrlsub P\isactrlsub a\isactrlsub d\ {\isasymequiv}\ eval{\isacharunderscore}{\kern0pt}extract\ X\isanewline}%
\SNIP{definition:dotBrakePad-----------4}{%
\ \ \ \ \ \ \ \ \ \ \ \ \ \ \ \ \ \ \ \ \ \ \ \ {\isacharparenleft}{\kern0pt}deref{\isacharunderscore}{\kern0pt}oid\isactrlsub B\isactrlsub r\isactrlsub a\isactrlsub k\isactrlsub e\isactrlsub P\isactrlsub a\isactrlsub d\ post\isactrlsub s\isactrlsub t\isactrlsub a\isactrlsub t\isactrlsub e\isanewline}%
\SNIP{definition:dotBrakePad-----------5}{%
\ \ \ \ \ \ \ \ \ \ \ \ \ \ \ \ \ \ \ \ \ \ \ \ \ \ {\isacharparenleft}{\kern0pt}select\isactrlsub B\isactrlsub r\isactrlsub a\isactrlsub k\isactrlsub e\isactrlsub P\isactrlsub a\isactrlsub d{\isasymW}{\isasymI}{\isasymD}{\isasymT}{\isasymH}{\isasymT}{\isasymI}{\isasymN}{\isasymM}{\isasymM}\ reconst\isactrlsub {\isasymT}\isactrlsub {\isacharunderscore}{\kern0pt}\isactrlsub b\isactrlsub a\isactrlsub s\isactrlsub e{\isacharparenright}{\kern0pt}{\isacharparenright}{\kern0pt}{\isachardoublequoteclose}}%
\SNIP{definition:dotBrakePad--------------0}{%
\setisabellecontext{Brake{\isacharunderscore}{\kern0pt}System}%
\isakeywordONE{definition}\isamarkupfalse%
\ dot\isactrlsub B\isactrlsub r\isactrlsub a\isactrlsub k\isactrlsub e\isactrlsub P\isactrlsub a\isactrlsub d{\isasymT}{\isasymH}{\isasymI}{\isasymC}{\isasymK}{\isasymN}{\isasymE}{\isasymS}{\isasymS}{\isasymI}{\isasymN}{\isasymM}{\isasymM}\ {\isacharcolon}{\kern0pt}{\isacharcolon}{\kern0pt}\isanewline}%
\SNIP{definition:dotBrakePad--------------1}{%
\ \ {\isachardoublequoteopen}BrakePad\ {\isasymRightarrow}\ Integer{\isachardoublequoteclose}\isanewline}%
\SNIP{definition:dotBrakePad--------------2}{%
\ \ \ \ \ \ \ \ \ \ \ \ \ \ {\isacharparenleft}{\kern0pt}{\isachardoublequoteopen}{\isacharparenleft}{\kern0pt}{\isadigit{1}}{\isacharparenleft}{\kern0pt}{\isacharunderscore}{\kern0pt}{\isacharparenright}{\kern0pt}{\isachardot}{\kern0pt}thicknessInMM\isactrlsub B\isactrlsub r\isactrlsub a\isactrlsub k\isactrlsub e\isactrlsub P\isactrlsub a\isactrlsub d{\isacharparenright}{\kern0pt}{\isachardoublequoteclose}\ {\isadigit{5}}{\isadigit{0}}{\isacharparenright}{\kern0pt}\ \isakeywordTWO{where}\isanewline}%
\SNIP{definition:dotBrakePad--------------3}{%
\ \ {\isachardoublequoteopen}{\isacharparenleft}{\kern0pt}X{\isacharparenright}{\kern0pt}{\isachardot}{\kern0pt}thicknessInMM\isactrlsub B\isactrlsub r\isactrlsub a\isactrlsub k\isactrlsub e\isactrlsub P\isactrlsub a\isactrlsub d\ {\isasymequiv}\ eval{\isacharunderscore}{\kern0pt}extract\ X\isanewline}%
\SNIP{definition:dotBrakePad--------------4}{%
\ \ \ \ \ \ \ \ \ \ \ \ \ \ \ \ \ \ \ \ \ \ \ \ {\isacharparenleft}{\kern0pt}deref{\isacharunderscore}{\kern0pt}oid\isactrlsub B\isactrlsub r\isactrlsub a\isactrlsub k\isactrlsub e\isactrlsub P\isactrlsub a\isactrlsub d\ post\isactrlsub s\isactrlsub t\isactrlsub a\isactrlsub t\isactrlsub e\isanewline}%
\SNIP{definition:dotBrakePad--------------5}{%
\ \ \ \ \ \ \ \ \ \ \ \ \ \ \ \ \ \ \ \ \ \ \ \ \ \ {\isacharparenleft}{\kern0pt}select\isactrlsub B\isactrlsub r\isactrlsub a\isactrlsub k\isactrlsub e\isactrlsub P\isactrlsub a\isactrlsub d{\isasymT}{\isasymH}{\isasymI}{\isasymC}{\isasymK}{\isasymN}{\isasymE}{\isasymS}{\isasymS}{\isasymI}{\isasymN}{\isasymM}{\isasymM}\ reconst\isactrlsub {\isasymT}\isactrlsub {\isacharunderscore}{\kern0pt}\isactrlsub b\isactrlsub a\isactrlsub s\isactrlsub e{\isacharparenright}{\kern0pt}{\isacharparenright}{\kern0pt}{\isachardoublequoteclose}}%
\SNIP{definition:dotBrakePad------------------at-pre-0}{%
\setisabellecontext{Brake{\isacharunderscore}{\kern0pt}System}%
\isakeywordONE{definition}\isamarkupfalse%
\ dot\isactrlsub B\isactrlsub r\isactrlsub a\isactrlsub k\isactrlsub e\isactrlsub P\isactrlsub a\isactrlsub d{\isasymS}{\isasymP}{\isasymE}{\isasymC}{\isasymI}{\isasymF}{\isasymI}{\isasymC}{\isasymA}{\isasymT}{\isasymI}{\isasymO}{\isasymN}{\isasymT}{\isasymY}{\isasymP}{\isasymE}{\isacharunderscore}{\kern0pt}at{\isacharunderscore}{\kern0pt}pre\ {\isacharcolon}{\kern0pt}{\isacharcolon}{\kern0pt}\isanewline}%
\SNIP{definition:dotBrakePad------------------at-pre-1}{%
\ \ {\isachardoublequoteopen}BrakePad\ {\isasymRightarrow}\ String{\isachardoublequoteclose}\isanewline}%
\SNIP{definition:dotBrakePad------------------at-pre-2}{%
\ \ \ \ \ \ \ \ \ \ \ \ \ \ {\isacharparenleft}{\kern0pt}{\isachardoublequoteopen}{\isacharparenleft}{\kern0pt}{\isadigit{1}}{\isacharparenleft}{\kern0pt}{\isacharunderscore}{\kern0pt}{\isacharparenright}{\kern0pt}{\isachardot}{\kern0pt}specificationType\isactrlsub B\isactrlsub r\isactrlsub a\isactrlsub k\isactrlsub e\isactrlsub P\isactrlsub a\isactrlsub d{\isacharat}{\kern0pt}pre{\isacharparenright}{\kern0pt}{\isachardoublequoteclose}\ {\isadigit{5}}{\isadigit{0}}{\isacharparenright}{\kern0pt}\ \isakeywordTWO{where}\isanewline}%
\SNIP{definition:dotBrakePad------------------at-pre-3}{%
\ \ {\isachardoublequoteopen}{\isacharparenleft}{\kern0pt}X{\isacharparenright}{\kern0pt}{\isachardot}{\kern0pt}specificationType\isactrlsub B\isactrlsub r\isactrlsub a\isactrlsub k\isactrlsub e\isactrlsub P\isactrlsub a\isactrlsub d{\isacharat}{\kern0pt}pre\ {\isasymequiv}\ eval{\isacharunderscore}{\kern0pt}extract\ X\isanewline}%
\SNIP{definition:dotBrakePad------------------at-pre-4}{%
\ \ \ \ \ \ \ \ \ \ \ \ \ \ \ \ \ \ \ \ \ \ \ \ {\isacharparenleft}{\kern0pt}deref{\isacharunderscore}{\kern0pt}oid\isactrlsub B\isactrlsub r\isactrlsub a\isactrlsub k\isactrlsub e\isactrlsub P\isactrlsub a\isactrlsub d\ pre\isactrlsub s\isactrlsub t\isactrlsub a\isactrlsub t\isactrlsub e\isanewline}%
\SNIP{definition:dotBrakePad------------------at-pre-5}{%
\ \ \ \ \ \ \ \ \ \ \ \ \ \ \ \ \ \ \ \ \ \ \ \ \ \ {\isacharparenleft}{\kern0pt}select\isactrlsub B\isactrlsub r\isactrlsub a\isactrlsub k\isactrlsub e\isactrlsub P\isactrlsub a\isactrlsub d{\isasymS}{\isasymP}{\isasymE}{\isasymC}{\isasymI}{\isasymF}{\isasymI}{\isasymC}{\isasymA}{\isasymT}{\isasymI}{\isasymO}{\isasymN}{\isasymT}{\isasymY}{\isasymP}{\isasymE}\ reconst\isactrlsub {\isasymT}\isactrlsub {\isacharunderscore}{\kern0pt}\isactrlsub b\isactrlsub a\isactrlsub s\isactrlsub e{\isacharparenright}{\kern0pt}{\isacharparenright}{\kern0pt}{\isachardoublequoteclose}}%
\SNIP{definition:dotBrakePad-----------at-pre-0}{%
\setisabellecontext{Brake{\isacharunderscore}{\kern0pt}System}%
\isakeywordONE{definition}\isamarkupfalse%
\ dot\isactrlsub B\isactrlsub r\isactrlsub a\isactrlsub k\isactrlsub e\isactrlsub P\isactrlsub a\isactrlsub d{\isasymO}{\isasymE}{\isasymM}{\isacharunderscore}{\kern0pt}{\isasymN}{\isasymU}{\isasymM}{\isasymB}{\isasymE}{\isasymR}{\isacharunderscore}{\kern0pt}at{\isacharunderscore}{\kern0pt}pre\ {\isacharcolon}{\kern0pt}{\isacharcolon}{\kern0pt}\isanewline}%
\SNIP{definition:dotBrakePad-----------at-pre-1}{%
\ \ {\isachardoublequoteopen}BrakePad\ {\isasymRightarrow}\ Integer{\isachardoublequoteclose}\isanewline}%
\SNIP{definition:dotBrakePad-----------at-pre-2}{%
\ \ \ \ \ \ \ \ \ \ \ \ \ \ {\isacharparenleft}{\kern0pt}{\isachardoublequoteopen}{\isacharparenleft}{\kern0pt}{\isadigit{1}}{\isacharparenleft}{\kern0pt}{\isacharunderscore}{\kern0pt}{\isacharparenright}{\kern0pt}{\isachardot}{\kern0pt}OEM{\isacharprime}{\kern0pt}{\isacharunderscore}{\kern0pt}number\isactrlsub B\isactrlsub r\isactrlsub a\isactrlsub k\isactrlsub e\isactrlsub P\isactrlsub a\isactrlsub d{\isacharat}{\kern0pt}pre{\isacharparenright}{\kern0pt}{\isachardoublequoteclose}\ {\isadigit{5}}{\isadigit{0}}{\isacharparenright}{\kern0pt}\ \isakeywordTWO{where}\isanewline}%
\SNIP{definition:dotBrakePad-----------at-pre-3}{%
\ \ {\isachardoublequoteopen}{\isacharparenleft}{\kern0pt}X{\isacharparenright}{\kern0pt}{\isachardot}{\kern0pt}OEM{\isacharunderscore}{\kern0pt}number\isactrlsub B\isactrlsub r\isactrlsub a\isactrlsub k\isactrlsub e\isactrlsub P\isactrlsub a\isactrlsub d{\isacharat}{\kern0pt}pre\ {\isasymequiv}\ eval{\isacharunderscore}{\kern0pt}extract\ X\isanewline}%
\SNIP{definition:dotBrakePad-----------at-pre-4}{%
\ \ \ \ \ \ \ \ \ \ \ \ \ \ \ \ \ \ \ \ \ \ \ \ {\isacharparenleft}{\kern0pt}deref{\isacharunderscore}{\kern0pt}oid\isactrlsub B\isactrlsub r\isactrlsub a\isactrlsub k\isactrlsub e\isactrlsub P\isactrlsub a\isactrlsub d\ pre\isactrlsub s\isactrlsub t\isactrlsub a\isactrlsub t\isactrlsub e\isanewline}%
\SNIP{definition:dotBrakePad-----------at-pre-5}{%
\ \ \ \ \ \ \ \ \ \ \ \ \ \ \ \ \ \ \ \ \ \ \ \ \ \ {\isacharparenleft}{\kern0pt}select\isactrlsub B\isactrlsub r\isactrlsub a\isactrlsub k\isactrlsub e\isactrlsub P\isactrlsub a\isactrlsub d{\isasymO}{\isasymE}{\isasymM}{\isacharunderscore}{\kern0pt}{\isasymN}{\isasymU}{\isasymM}{\isasymB}{\isasymE}{\isasymR}\ reconst\isactrlsub {\isasymT}\isactrlsub {\isacharunderscore}{\kern0pt}\isactrlsub b\isactrlsub a\isactrlsub s\isactrlsub e{\isacharparenright}{\kern0pt}{\isacharparenright}{\kern0pt}{\isachardoublequoteclose}}%
\SNIP{definition:dotBrakePad----------------at-pre-0}{%
\setisabellecontext{Brake{\isacharunderscore}{\kern0pt}System}%
\isakeywordONE{definition}\isamarkupfalse%
\ dot\isactrlsub B\isactrlsub r\isactrlsub a\isactrlsub k\isactrlsub e\isactrlsub P\isactrlsub a\isactrlsub d{\isasymF}{\isasymI}{\isasymT}{\isasymT}{\isasymI}{\isasymN}{\isasymG}{\isasymP}{\isasymO}{\isasymS}{\isasymI}{\isasymT}{\isasymI}{\isasymO}{\isasymN}{\isacharunderscore}{\kern0pt}at{\isacharunderscore}{\kern0pt}pre\ {\isacharcolon}{\kern0pt}{\isacharcolon}{\kern0pt}\isanewline}%
\SNIP{definition:dotBrakePad----------------at-pre-1}{%
\ \ {\isachardoublequoteopen}BrakePad\ {\isasymRightarrow}\ String{\isachardoublequoteclose}\isanewline}%
\SNIP{definition:dotBrakePad----------------at-pre-2}{%
\ \ \ \ \ \ \ \ \ \ \ \ \ \ {\isacharparenleft}{\kern0pt}{\isachardoublequoteopen}{\isacharparenleft}{\kern0pt}{\isadigit{1}}{\isacharparenleft}{\kern0pt}{\isacharunderscore}{\kern0pt}{\isacharparenright}{\kern0pt}{\isachardot}{\kern0pt}fittingPosition\isactrlsub B\isactrlsub r\isactrlsub a\isactrlsub k\isactrlsub e\isactrlsub P\isactrlsub a\isactrlsub d{\isacharat}{\kern0pt}pre{\isacharparenright}{\kern0pt}{\isachardoublequoteclose}\ {\isadigit{5}}{\isadigit{0}}{\isacharparenright}{\kern0pt}\ \isakeywordTWO{where}\isanewline}%
\SNIP{definition:dotBrakePad----------------at-pre-3}{%
\ \ {\isachardoublequoteopen}{\isacharparenleft}{\kern0pt}X{\isacharparenright}{\kern0pt}{\isachardot}{\kern0pt}fittingPosition\isactrlsub B\isactrlsub r\isactrlsub a\isactrlsub k\isactrlsub e\isactrlsub P\isactrlsub a\isactrlsub d{\isacharat}{\kern0pt}pre\ {\isasymequiv}\ eval{\isacharunderscore}{\kern0pt}extract\ X\isanewline}%
\SNIP{definition:dotBrakePad----------------at-pre-4}{%
\ \ \ \ \ \ \ \ \ \ \ \ \ \ \ \ \ \ \ \ \ \ \ \ {\isacharparenleft}{\kern0pt}deref{\isacharunderscore}{\kern0pt}oid\isactrlsub B\isactrlsub r\isactrlsub a\isactrlsub k\isactrlsub e\isactrlsub P\isactrlsub a\isactrlsub d\ pre\isactrlsub s\isactrlsub t\isactrlsub a\isactrlsub t\isactrlsub e\isanewline}%
\SNIP{definition:dotBrakePad----------------at-pre-5}{%
\ \ \ \ \ \ \ \ \ \ \ \ \ \ \ \ \ \ \ \ \ \ \ \ \ \ {\isacharparenleft}{\kern0pt}select\isactrlsub B\isactrlsub r\isactrlsub a\isactrlsub k\isactrlsub e\isactrlsub P\isactrlsub a\isactrlsub d{\isasymF}{\isasymI}{\isasymT}{\isasymT}{\isasymI}{\isasymN}{\isasymG}{\isasymP}{\isasymO}{\isasymS}{\isasymI}{\isasymT}{\isasymI}{\isasymO}{\isasymN}\ reconst\isactrlsub {\isasymT}\isactrlsub {\isacharunderscore}{\kern0pt}\isactrlsub b\isactrlsub a\isactrlsub s\isactrlsub e{\isacharparenright}{\kern0pt}{\isacharparenright}{\kern0pt}{\isachardoublequoteclose}}%
\SNIP{definition:dotBrakePad---at-pre-0}{%
\setisabellecontext{Brake{\isacharunderscore}{\kern0pt}System}%
\isakeywordONE{definition}\isamarkupfalse%
\ dot\isactrlsub B\isactrlsub r\isactrlsub a\isactrlsub k\isactrlsub e\isactrlsub P\isactrlsub a\isactrlsub d{\isasymI}{\isasymD}{\isacharunderscore}{\kern0pt}at{\isacharunderscore}{\kern0pt}pre\ {\isacharcolon}{\kern0pt}{\isacharcolon}{\kern0pt}\ {\isachardoublequoteopen}BrakePad\ {\isasymRightarrow}\ String{\isachardoublequoteclose}\isanewline}%
\SNIP{definition:dotBrakePad---at-pre-1}{%
\ \ \ \ \ \ \ \ \ \ \ \ \ \ {\isacharparenleft}{\kern0pt}{\isachardoublequoteopen}{\isacharparenleft}{\kern0pt}{\isadigit{1}}{\isacharparenleft}{\kern0pt}{\isacharunderscore}{\kern0pt}{\isacharparenright}{\kern0pt}{\isachardot}{\kern0pt}id\isactrlsub B\isactrlsub r\isactrlsub a\isactrlsub k\isactrlsub e\isactrlsub P\isactrlsub a\isactrlsub d{\isacharat}{\kern0pt}pre{\isacharparenright}{\kern0pt}{\isachardoublequoteclose}\ {\isadigit{5}}{\isadigit{0}}{\isacharparenright}{\kern0pt}\ \isakeywordTWO{where}\isanewline}%
\SNIP{definition:dotBrakePad---at-pre-2}{%
\ \ {\isachardoublequoteopen}{\isacharparenleft}{\kern0pt}X{\isacharparenright}{\kern0pt}{\isachardot}{\kern0pt}id\isactrlsub B\isactrlsub r\isactrlsub a\isactrlsub k\isactrlsub e\isactrlsub P\isactrlsub a\isactrlsub d{\isacharat}{\kern0pt}pre\ {\isasymequiv}\ eval{\isacharunderscore}{\kern0pt}extract\ X\isanewline}%
\SNIP{definition:dotBrakePad---at-pre-3}{%
\ \ \ \ \ \ \ \ \ \ \ \ \ \ \ \ \ \ \ \ \ \ \ \ {\isacharparenleft}{\kern0pt}deref{\isacharunderscore}{\kern0pt}oid\isactrlsub B\isactrlsub r\isactrlsub a\isactrlsub k\isactrlsub e\isactrlsub P\isactrlsub a\isactrlsub d\ pre\isactrlsub s\isactrlsub t\isactrlsub a\isactrlsub t\isactrlsub e\isanewline}%
\SNIP{definition:dotBrakePad---at-pre-4}{%
\ \ \ \ \ \ \ \ \ \ \ \ \ \ \ \ \ \ \ \ \ \ \ \ \ \ {\isacharparenleft}{\kern0pt}select\isactrlsub B\isactrlsub r\isactrlsub a\isactrlsub k\isactrlsub e\isactrlsub P\isactrlsub a\isactrlsub d{\isasymI}{\isasymD}\ reconst\isactrlsub {\isasymT}\isactrlsub {\isacharunderscore}{\kern0pt}\isactrlsub b\isactrlsub a\isactrlsub s\isactrlsub e{\isacharparenright}{\kern0pt}{\isacharparenright}{\kern0pt}{\isachardoublequoteclose}}%
\SNIP{definition:dotBrakePad------------at-pre-0}{%
\setisabellecontext{Brake{\isacharunderscore}{\kern0pt}System}%
\isakeywordONE{definition}\isamarkupfalse%
\ dot\isactrlsub B\isactrlsub r\isactrlsub a\isactrlsub k\isactrlsub e\isactrlsub P\isactrlsub a\isactrlsub d{\isasymW}{\isasymE}{\isasymA}{\isasymR}{\isasymW}{\isasymA}{\isasymR}{\isasymN}{\isasymI}{\isasymN}{\isasymG}{\isacharunderscore}{\kern0pt}at{\isacharunderscore}{\kern0pt}pre\ {\isacharcolon}{\kern0pt}{\isacharcolon}{\kern0pt}\isanewline}%
\SNIP{definition:dotBrakePad------------at-pre-1}{%
\ \ {\isachardoublequoteopen}BrakePad\ {\isasymRightarrow}\ Boolean{\isachardoublequoteclose}\isanewline}%
\SNIP{definition:dotBrakePad------------at-pre-2}{%
\ \ \ \ \ \ \ \ \ \ \ \ \ \ {\isacharparenleft}{\kern0pt}{\isachardoublequoteopen}{\isacharparenleft}{\kern0pt}{\isadigit{1}}{\isacharparenleft}{\kern0pt}{\isacharunderscore}{\kern0pt}{\isacharparenright}{\kern0pt}{\isachardot}{\kern0pt}wearWarning\isactrlsub B\isactrlsub r\isactrlsub a\isactrlsub k\isactrlsub e\isactrlsub P\isactrlsub a\isactrlsub d{\isacharat}{\kern0pt}pre{\isacharparenright}{\kern0pt}{\isachardoublequoteclose}\ {\isadigit{5}}{\isadigit{0}}{\isacharparenright}{\kern0pt}\ \isakeywordTWO{where}\isanewline}%
\SNIP{definition:dotBrakePad------------at-pre-3}{%
\ \ {\isachardoublequoteopen}{\isacharparenleft}{\kern0pt}X{\isacharparenright}{\kern0pt}{\isachardot}{\kern0pt}wearWarning\isactrlsub B\isactrlsub r\isactrlsub a\isactrlsub k\isactrlsub e\isactrlsub P\isactrlsub a\isactrlsub d{\isacharat}{\kern0pt}pre\ {\isasymequiv}\ eval{\isacharunderscore}{\kern0pt}extract\ X\isanewline}%
\SNIP{definition:dotBrakePad------------at-pre-4}{%
\ \ \ \ \ \ \ \ \ \ \ \ \ \ \ \ \ \ \ \ \ \ \ \ {\isacharparenleft}{\kern0pt}deref{\isacharunderscore}{\kern0pt}oid\isactrlsub B\isactrlsub r\isactrlsub a\isactrlsub k\isactrlsub e\isactrlsub P\isactrlsub a\isactrlsub d\ pre\isactrlsub s\isactrlsub t\isactrlsub a\isactrlsub t\isactrlsub e\isanewline}%
\SNIP{definition:dotBrakePad------------at-pre-5}{%
\ \ \ \ \ \ \ \ \ \ \ \ \ \ \ \ \ \ \ \ \ \ \ \ \ \ {\isacharparenleft}{\kern0pt}select\isactrlsub B\isactrlsub r\isactrlsub a\isactrlsub k\isactrlsub e\isactrlsub P\isactrlsub a\isactrlsub d{\isasymW}{\isasymE}{\isasymA}{\isasymR}{\isasymW}{\isasymA}{\isasymR}{\isasymN}{\isasymI}{\isasymN}{\isasymG}\ reconst\isactrlsub {\isasymT}\isactrlsub {\isacharunderscore}{\kern0pt}\isactrlsub b\isactrlsub a\isactrlsub s\isactrlsub e{\isacharparenright}{\kern0pt}{\isacharparenright}{\kern0pt}{\isachardoublequoteclose}}%
\SNIP{definition:dotBrakePad-----------at-pre-0}{%
\setisabellecontext{Brake{\isacharunderscore}{\kern0pt}System}%
\isakeywordONE{definition}\isamarkupfalse%
\ dot\isactrlsub B\isactrlsub r\isactrlsub a\isactrlsub k\isactrlsub e\isactrlsub P\isactrlsub a\isactrlsub d{\isasymH}{\isasymE}{\isasymI}{\isasymG}{\isasymH}{\isasymT}{\isasymI}{\isasymN}{\isasymM}{\isasymM}{\isacharunderscore}{\kern0pt}at{\isacharunderscore}{\kern0pt}pre\ {\isacharcolon}{\kern0pt}{\isacharcolon}{\kern0pt}\isanewline}%
\SNIP{definition:dotBrakePad-----------at-pre-1}{%
\ \ {\isachardoublequoteopen}BrakePad\ {\isasymRightarrow}\ Integer{\isachardoublequoteclose}\isanewline}%
\SNIP{definition:dotBrakePad-----------at-pre-2}{%
\ \ \ \ \ \ \ \ \ \ \ \ \ \ {\isacharparenleft}{\kern0pt}{\isachardoublequoteopen}{\isacharparenleft}{\kern0pt}{\isadigit{1}}{\isacharparenleft}{\kern0pt}{\isacharunderscore}{\kern0pt}{\isacharparenright}{\kern0pt}{\isachardot}{\kern0pt}heightInMM\isactrlsub B\isactrlsub r\isactrlsub a\isactrlsub k\isactrlsub e\isactrlsub P\isactrlsub a\isactrlsub d{\isacharat}{\kern0pt}pre{\isacharparenright}{\kern0pt}{\isachardoublequoteclose}\ {\isadigit{5}}{\isadigit{0}}{\isacharparenright}{\kern0pt}\ \isakeywordTWO{where}\isanewline}%
\SNIP{definition:dotBrakePad-----------at-pre-3}{%
\ \ {\isachardoublequoteopen}{\isacharparenleft}{\kern0pt}X{\isacharparenright}{\kern0pt}{\isachardot}{\kern0pt}heightInMM\isactrlsub B\isactrlsub r\isactrlsub a\isactrlsub k\isactrlsub e\isactrlsub P\isactrlsub a\isactrlsub d{\isacharat}{\kern0pt}pre\ {\isasymequiv}\ eval{\isacharunderscore}{\kern0pt}extract\ X\isanewline}%
\SNIP{definition:dotBrakePad-----------at-pre-4}{%
\ \ \ \ \ \ \ \ \ \ \ \ \ \ \ \ \ \ \ \ \ \ \ \ {\isacharparenleft}{\kern0pt}deref{\isacharunderscore}{\kern0pt}oid\isactrlsub B\isactrlsub r\isactrlsub a\isactrlsub k\isactrlsub e\isactrlsub P\isactrlsub a\isactrlsub d\ pre\isactrlsub s\isactrlsub t\isactrlsub a\isactrlsub t\isactrlsub e\isanewline}%
\SNIP{definition:dotBrakePad-----------at-pre-5}{%
\ \ \ \ \ \ \ \ \ \ \ \ \ \ \ \ \ \ \ \ \ \ \ \ \ \ {\isacharparenleft}{\kern0pt}select\isactrlsub B\isactrlsub r\isactrlsub a\isactrlsub k\isactrlsub e\isactrlsub P\isactrlsub a\isactrlsub d{\isasymH}{\isasymE}{\isasymI}{\isasymG}{\isasymH}{\isasymT}{\isasymI}{\isasymN}{\isasymM}{\isasymM}\ reconst\isactrlsub {\isasymT}\isactrlsub {\isacharunderscore}{\kern0pt}\isactrlsub b\isactrlsub a\isactrlsub s\isactrlsub e{\isacharparenright}{\kern0pt}{\isacharparenright}{\kern0pt}{\isachardoublequoteclose}}%
\SNIP{definition:dotBrakePad-----------at-pre-0}{%
\setisabellecontext{Brake{\isacharunderscore}{\kern0pt}System}%
\isakeywordONE{definition}\isamarkupfalse%
\ dot\isactrlsub B\isactrlsub r\isactrlsub a\isactrlsub k\isactrlsub e\isactrlsub P\isactrlsub a\isactrlsub d{\isasymW}{\isasymI}{\isasymD}{\isasymT}{\isasymH}{\isasymT}{\isasymI}{\isasymN}{\isasymM}{\isasymM}{\isacharunderscore}{\kern0pt}at{\isacharunderscore}{\kern0pt}pre\ {\isacharcolon}{\kern0pt}{\isacharcolon}{\kern0pt}\isanewline}%
\SNIP{definition:dotBrakePad-----------at-pre-1}{%
\ \ {\isachardoublequoteopen}BrakePad\ {\isasymRightarrow}\ Integer{\isachardoublequoteclose}\isanewline}%
\SNIP{definition:dotBrakePad-----------at-pre-2}{%
\ \ \ \ \ \ \ \ \ \ \ \ \ \ {\isacharparenleft}{\kern0pt}{\isachardoublequoteopen}{\isacharparenleft}{\kern0pt}{\isadigit{1}}{\isacharparenleft}{\kern0pt}{\isacharunderscore}{\kern0pt}{\isacharparenright}{\kern0pt}{\isachardot}{\kern0pt}widthInMM\isactrlsub B\isactrlsub r\isactrlsub a\isactrlsub k\isactrlsub e\isactrlsub P\isactrlsub a\isactrlsub d{\isacharat}{\kern0pt}pre{\isacharparenright}{\kern0pt}{\isachardoublequoteclose}\ {\isadigit{5}}{\isadigit{0}}{\isacharparenright}{\kern0pt}\ \isakeywordTWO{where}\isanewline}%
\SNIP{definition:dotBrakePad-----------at-pre-3}{%
\ \ {\isachardoublequoteopen}{\isacharparenleft}{\kern0pt}X{\isacharparenright}{\kern0pt}{\isachardot}{\kern0pt}widthInMM\isactrlsub B\isactrlsub r\isactrlsub a\isactrlsub k\isactrlsub e\isactrlsub P\isactrlsub a\isactrlsub d{\isacharat}{\kern0pt}pre\ {\isasymequiv}\ eval{\isacharunderscore}{\kern0pt}extract\ X\isanewline}%
\SNIP{definition:dotBrakePad-----------at-pre-4}{%
\ \ \ \ \ \ \ \ \ \ \ \ \ \ \ \ \ \ \ \ \ \ \ \ {\isacharparenleft}{\kern0pt}deref{\isacharunderscore}{\kern0pt}oid\isactrlsub B\isactrlsub r\isactrlsub a\isactrlsub k\isactrlsub e\isactrlsub P\isactrlsub a\isactrlsub d\ pre\isactrlsub s\isactrlsub t\isactrlsub a\isactrlsub t\isactrlsub e\isanewline}%
\SNIP{definition:dotBrakePad-----------at-pre-5}{%
\ \ \ \ \ \ \ \ \ \ \ \ \ \ \ \ \ \ \ \ \ \ \ \ \ \ {\isacharparenleft}{\kern0pt}select\isactrlsub B\isactrlsub r\isactrlsub a\isactrlsub k\isactrlsub e\isactrlsub P\isactrlsub a\isactrlsub d{\isasymW}{\isasymI}{\isasymD}{\isasymT}{\isasymH}{\isasymT}{\isasymI}{\isasymN}{\isasymM}{\isasymM}\ reconst\isactrlsub {\isasymT}\isactrlsub {\isacharunderscore}{\kern0pt}\isactrlsub b\isactrlsub a\isactrlsub s\isactrlsub e{\isacharparenright}{\kern0pt}{\isacharparenright}{\kern0pt}{\isachardoublequoteclose}}%
\SNIP{definition:dotBrakePad--------------at-pre-0}{%
\setisabellecontext{Brake{\isacharunderscore}{\kern0pt}System}%
\isakeywordONE{definition}\isamarkupfalse%
\ dot\isactrlsub B\isactrlsub r\isactrlsub a\isactrlsub k\isactrlsub e\isactrlsub P\isactrlsub a\isactrlsub d{\isasymT}{\isasymH}{\isasymI}{\isasymC}{\isasymK}{\isasymN}{\isasymE}{\isasymS}{\isasymS}{\isasymI}{\isasymN}{\isasymM}{\isasymM}{\isacharunderscore}{\kern0pt}at{\isacharunderscore}{\kern0pt}pre\ {\isacharcolon}{\kern0pt}{\isacharcolon}{\kern0pt}\isanewline}%
\SNIP{definition:dotBrakePad--------------at-pre-1}{%
\ \ {\isachardoublequoteopen}BrakePad\ {\isasymRightarrow}\ Integer{\isachardoublequoteclose}\isanewline}%
\SNIP{definition:dotBrakePad--------------at-pre-2}{%
\ \ \ \ \ \ \ \ \ \ \ \ \ \ {\isacharparenleft}{\kern0pt}{\isachardoublequoteopen}{\isacharparenleft}{\kern0pt}{\isadigit{1}}{\isacharparenleft}{\kern0pt}{\isacharunderscore}{\kern0pt}{\isacharparenright}{\kern0pt}{\isachardot}{\kern0pt}thicknessInMM\isactrlsub B\isactrlsub r\isactrlsub a\isactrlsub k\isactrlsub e\isactrlsub P\isactrlsub a\isactrlsub d{\isacharat}{\kern0pt}pre{\isacharparenright}{\kern0pt}{\isachardoublequoteclose}\ {\isadigit{5}}{\isadigit{0}}{\isacharparenright}{\kern0pt}\ \isakeywordTWO{where}\isanewline}%
\SNIP{definition:dotBrakePad--------------at-pre-3}{%
\ \ {\isachardoublequoteopen}{\isacharparenleft}{\kern0pt}X{\isacharparenright}{\kern0pt}{\isachardot}{\kern0pt}thicknessInMM\isactrlsub B\isactrlsub r\isactrlsub a\isactrlsub k\isactrlsub e\isactrlsub P\isactrlsub a\isactrlsub d{\isacharat}{\kern0pt}pre\ {\isasymequiv}\ eval{\isacharunderscore}{\kern0pt}extract\ X\isanewline}%
\SNIP{definition:dotBrakePad--------------at-pre-4}{%
\ \ \ \ \ \ \ \ \ \ \ \ \ \ \ \ \ \ \ \ \ \ \ \ {\isacharparenleft}{\kern0pt}deref{\isacharunderscore}{\kern0pt}oid\isactrlsub B\isactrlsub r\isactrlsub a\isactrlsub k\isactrlsub e\isactrlsub P\isactrlsub a\isactrlsub d\ pre\isactrlsub s\isactrlsub t\isactrlsub a\isactrlsub t\isactrlsub e\isanewline}%
\SNIP{definition:dotBrakePad--------------at-pre-5}{%
\ \ \ \ \ \ \ \ \ \ \ \ \ \ \ \ \ \ \ \ \ \ \ \ \ \ {\isacharparenleft}{\kern0pt}select\isactrlsub B\isactrlsub r\isactrlsub a\isactrlsub k\isactrlsub e\isactrlsub P\isactrlsub a\isactrlsub d{\isasymT}{\isasymH}{\isasymI}{\isasymC}{\isasymK}{\isasymN}{\isasymE}{\isasymS}{\isasymS}{\isasymI}{\isasymN}{\isasymM}{\isasymM}\ reconst\isactrlsub {\isasymT}\isactrlsub {\isacharunderscore}{\kern0pt}\isactrlsub b\isactrlsub a\isactrlsub s\isactrlsub e{\isacharparenright}{\kern0pt}{\isacharparenright}{\kern0pt}{\isachardoublequoteclose}}%
\SNIP{definition:dotBrakeCaliper------------------0}{%
\setisabellecontext{Brake{\isacharunderscore}{\kern0pt}System}%
\isakeywordONE{definition}\isamarkupfalse%
\ dot\isactrlsub B\isactrlsub r\isactrlsub a\isactrlsub k\isactrlsub e\isactrlsub C\isactrlsub a\isactrlsub l\isactrlsub i\isactrlsub p\isactrlsub e\isactrlsub r{\isasymS}{\isasymP}{\isasymE}{\isasymC}{\isasymI}{\isasymF}{\isasymI}{\isasymC}{\isasymA}{\isasymT}{\isasymI}{\isasymO}{\isasymN}{\isasymT}{\isasymY}{\isasymP}{\isasymE}\ {\isacharcolon}{\kern0pt}{\isacharcolon}{\kern0pt}\isanewline}%
\SNIP{definition:dotBrakeCaliper------------------1}{%
\ \ {\isachardoublequoteopen}BrakeCaliper\ {\isasymRightarrow}\ String{\isachardoublequoteclose}\isanewline}%
\SNIP{definition:dotBrakeCaliper------------------2}{%
\ \ \ \ \ \ \ \ \ \ \ \ \ \ {\isacharparenleft}{\kern0pt}{\isachardoublequoteopen}{\isacharparenleft}{\kern0pt}{\isadigit{1}}{\isacharparenleft}{\kern0pt}{\isacharunderscore}{\kern0pt}{\isacharparenright}{\kern0pt}{\isachardot}{\kern0pt}specificationType\isactrlsub B\isactrlsub r\isactrlsub a\isactrlsub k\isactrlsub e\isactrlsub C\isactrlsub a\isactrlsub l\isactrlsub i\isactrlsub p\isactrlsub e\isactrlsub r{\isacharparenright}{\kern0pt}{\isachardoublequoteclose}\ {\isadigit{5}}{\isadigit{0}}{\isacharparenright}{\kern0pt}\ \isakeywordTWO{where}\isanewline}%
\SNIP{definition:dotBrakeCaliper------------------3}{%
\ \ {\isachardoublequoteopen}{\isacharparenleft}{\kern0pt}X{\isacharparenright}{\kern0pt}{\isachardot}{\kern0pt}specificationType\isactrlsub B\isactrlsub r\isactrlsub a\isactrlsub k\isactrlsub e\isactrlsub C\isactrlsub a\isactrlsub l\isactrlsub i\isactrlsub p\isactrlsub e\isactrlsub r\ {\isasymequiv}\ eval{\isacharunderscore}{\kern0pt}extract\ X\isanewline}%
\SNIP{definition:dotBrakeCaliper------------------4}{%
\ \ \ \ \ \ \ \ \ \ \ \ \ \ \ \ \ \ \ \ \ \ \ \ {\isacharparenleft}{\kern0pt}deref{\isacharunderscore}{\kern0pt}oid\isactrlsub B\isactrlsub r\isactrlsub a\isactrlsub k\isactrlsub e\isactrlsub C\isactrlsub a\isactrlsub l\isactrlsub i\isactrlsub p\isactrlsub e\isactrlsub r\ post\isactrlsub s\isactrlsub t\isactrlsub a\isactrlsub t\isactrlsub e\isanewline}%
\SNIP{definition:dotBrakeCaliper------------------5}{%
\ \ \ \ \ \ \ \ \ \ \ \ \ \ \ \ \ \ \ \ \ \ \ \ \ \ {\isacharparenleft}{\kern0pt}select\isactrlsub B\isactrlsub r\isactrlsub a\isactrlsub k\isactrlsub e\isactrlsub C\isactrlsub a\isactrlsub l\isactrlsub i\isactrlsub p\isactrlsub e\isactrlsub r{\isasymS}{\isasymP}{\isasymE}{\isasymC}{\isasymI}{\isasymF}{\isasymI}{\isasymC}{\isasymA}{\isasymT}{\isasymI}{\isasymO}{\isasymN}{\isasymT}{\isasymY}{\isasymP}{\isasymE}\ reconst\isactrlsub {\isasymT}\isactrlsub {\isacharunderscore}{\kern0pt}\isactrlsub b\isactrlsub a\isactrlsub s\isactrlsub e{\isacharparenright}{\kern0pt}{\isacharparenright}{\kern0pt}{\isachardoublequoteclose}}%
\SNIP{definition:dotBrakeCaliper-----------0}{%
\setisabellecontext{Brake{\isacharunderscore}{\kern0pt}System}%
\isakeywordONE{definition}\isamarkupfalse%
\ dot\isactrlsub B\isactrlsub r\isactrlsub a\isactrlsub k\isactrlsub e\isactrlsub C\isactrlsub a\isactrlsub l\isactrlsub i\isactrlsub p\isactrlsub e\isactrlsub r{\isasymO}{\isasymE}{\isasymM}{\isacharunderscore}{\kern0pt}{\isasymN}{\isasymU}{\isasymM}{\isasymB}{\isasymE}{\isasymR}\ {\isacharcolon}{\kern0pt}{\isacharcolon}{\kern0pt}\isanewline}%
\SNIP{definition:dotBrakeCaliper-----------1}{%
\ \ {\isachardoublequoteopen}BrakeCaliper\ {\isasymRightarrow}\ Integer{\isachardoublequoteclose}\isanewline}%
\SNIP{definition:dotBrakeCaliper-----------2}{%
\ \ \ \ \ \ \ \ \ \ \ \ \ \ {\isacharparenleft}{\kern0pt}{\isachardoublequoteopen}{\isacharparenleft}{\kern0pt}{\isadigit{1}}{\isacharparenleft}{\kern0pt}{\isacharunderscore}{\kern0pt}{\isacharparenright}{\kern0pt}{\isachardot}{\kern0pt}OEM{\isacharprime}{\kern0pt}{\isacharunderscore}{\kern0pt}number\isactrlsub B\isactrlsub r\isactrlsub a\isactrlsub k\isactrlsub e\isactrlsub C\isactrlsub a\isactrlsub l\isactrlsub i\isactrlsub p\isactrlsub e\isactrlsub r{\isacharparenright}{\kern0pt}{\isachardoublequoteclose}\ {\isadigit{5}}{\isadigit{0}}{\isacharparenright}{\kern0pt}\ \isakeywordTWO{where}\isanewline}%
\SNIP{definition:dotBrakeCaliper-----------3}{%
\ \ {\isachardoublequoteopen}{\isacharparenleft}{\kern0pt}X{\isacharparenright}{\kern0pt}{\isachardot}{\kern0pt}OEM{\isacharunderscore}{\kern0pt}number\isactrlsub B\isactrlsub r\isactrlsub a\isactrlsub k\isactrlsub e\isactrlsub C\isactrlsub a\isactrlsub l\isactrlsub i\isactrlsub p\isactrlsub e\isactrlsub r\ {\isasymequiv}\ eval{\isacharunderscore}{\kern0pt}extract\ X\isanewline}%
\SNIP{definition:dotBrakeCaliper-----------4}{%
\ \ \ \ \ \ \ \ \ \ \ \ \ \ \ \ \ \ \ \ \ \ \ \ {\isacharparenleft}{\kern0pt}deref{\isacharunderscore}{\kern0pt}oid\isactrlsub B\isactrlsub r\isactrlsub a\isactrlsub k\isactrlsub e\isactrlsub C\isactrlsub a\isactrlsub l\isactrlsub i\isactrlsub p\isactrlsub e\isactrlsub r\ post\isactrlsub s\isactrlsub t\isactrlsub a\isactrlsub t\isactrlsub e\isanewline}%
\SNIP{definition:dotBrakeCaliper-----------5}{%
\ \ \ \ \ \ \ \ \ \ \ \ \ \ \ \ \ \ \ \ \ \ \ \ \ \ {\isacharparenleft}{\kern0pt}select\isactrlsub B\isactrlsub r\isactrlsub a\isactrlsub k\isactrlsub e\isactrlsub C\isactrlsub a\isactrlsub l\isactrlsub i\isactrlsub p\isactrlsub e\isactrlsub r{\isasymO}{\isasymE}{\isasymM}{\isacharunderscore}{\kern0pt}{\isasymN}{\isasymU}{\isasymM}{\isasymB}{\isasymE}{\isasymR}\ reconst\isactrlsub {\isasymT}\isactrlsub {\isacharunderscore}{\kern0pt}\isactrlsub b\isactrlsub a\isactrlsub s\isactrlsub e{\isacharparenright}{\kern0pt}{\isacharparenright}{\kern0pt}{\isachardoublequoteclose}}%
\SNIP{definition:dotBrakeCaliper----------------0}{%
\setisabellecontext{Brake{\isacharunderscore}{\kern0pt}System}%
\isakeywordONE{definition}\isamarkupfalse%
\ dot\isactrlsub B\isactrlsub r\isactrlsub a\isactrlsub k\isactrlsub e\isactrlsub C\isactrlsub a\isactrlsub l\isactrlsub i\isactrlsub p\isactrlsub e\isactrlsub r{\isasymF}{\isasymI}{\isasymT}{\isasymT}{\isasymI}{\isasymN}{\isasymG}{\isasymP}{\isasymO}{\isasymS}{\isasymI}{\isasymT}{\isasymI}{\isasymO}{\isasymN}\ {\isacharcolon}{\kern0pt}{\isacharcolon}{\kern0pt}\isanewline}%
\SNIP{definition:dotBrakeCaliper----------------1}{%
\ \ {\isachardoublequoteopen}BrakeCaliper\ {\isasymRightarrow}\ String{\isachardoublequoteclose}\isanewline}%
\SNIP{definition:dotBrakeCaliper----------------2}{%
\ \ \ \ \ \ \ \ \ \ \ \ \ \ {\isacharparenleft}{\kern0pt}{\isachardoublequoteopen}{\isacharparenleft}{\kern0pt}{\isadigit{1}}{\isacharparenleft}{\kern0pt}{\isacharunderscore}{\kern0pt}{\isacharparenright}{\kern0pt}{\isachardot}{\kern0pt}fittingPosition\isactrlsub B\isactrlsub r\isactrlsub a\isactrlsub k\isactrlsub e\isactrlsub C\isactrlsub a\isactrlsub l\isactrlsub i\isactrlsub p\isactrlsub e\isactrlsub r{\isacharparenright}{\kern0pt}{\isachardoublequoteclose}\ {\isadigit{5}}{\isadigit{0}}{\isacharparenright}{\kern0pt}\ \isakeywordTWO{where}\isanewline}%
\SNIP{definition:dotBrakeCaliper----------------3}{%
\ \ {\isachardoublequoteopen}{\isacharparenleft}{\kern0pt}X{\isacharparenright}{\kern0pt}{\isachardot}{\kern0pt}fittingPosition\isactrlsub B\isactrlsub r\isactrlsub a\isactrlsub k\isactrlsub e\isactrlsub C\isactrlsub a\isactrlsub l\isactrlsub i\isactrlsub p\isactrlsub e\isactrlsub r\ {\isasymequiv}\ eval{\isacharunderscore}{\kern0pt}extract\ X\isanewline}%
\SNIP{definition:dotBrakeCaliper----------------4}{%
\ \ \ \ \ \ \ \ \ \ \ \ \ \ \ \ \ \ \ \ \ \ \ \ {\isacharparenleft}{\kern0pt}deref{\isacharunderscore}{\kern0pt}oid\isactrlsub B\isactrlsub r\isactrlsub a\isactrlsub k\isactrlsub e\isactrlsub C\isactrlsub a\isactrlsub l\isactrlsub i\isactrlsub p\isactrlsub e\isactrlsub r\ post\isactrlsub s\isactrlsub t\isactrlsub a\isactrlsub t\isactrlsub e\isanewline}%
\SNIP{definition:dotBrakeCaliper----------------5}{%
\ \ \ \ \ \ \ \ \ \ \ \ \ \ \ \ \ \ \ \ \ \ \ \ \ \ {\isacharparenleft}{\kern0pt}select\isactrlsub B\isactrlsub r\isactrlsub a\isactrlsub k\isactrlsub e\isactrlsub C\isactrlsub a\isactrlsub l\isactrlsub i\isactrlsub p\isactrlsub e\isactrlsub r{\isasymF}{\isasymI}{\isasymT}{\isasymT}{\isasymI}{\isasymN}{\isasymG}{\isasymP}{\isasymO}{\isasymS}{\isasymI}{\isasymT}{\isasymI}{\isasymO}{\isasymN}\ reconst\isactrlsub {\isasymT}\isactrlsub {\isacharunderscore}{\kern0pt}\isactrlsub b\isactrlsub a\isactrlsub s\isactrlsub e{\isacharparenright}{\kern0pt}{\isacharparenright}{\kern0pt}{\isachardoublequoteclose}}%
\SNIP{definition:dotBrakeCaliper---0}{%
\setisabellecontext{Brake{\isacharunderscore}{\kern0pt}System}%
\isakeywordONE{definition}\isamarkupfalse%
\ dot\isactrlsub B\isactrlsub r\isactrlsub a\isactrlsub k\isactrlsub e\isactrlsub C\isactrlsub a\isactrlsub l\isactrlsub i\isactrlsub p\isactrlsub e\isactrlsub r{\isasymI}{\isasymD}\ {\isacharcolon}{\kern0pt}{\isacharcolon}{\kern0pt}\ {\isachardoublequoteopen}BrakeCaliper\ {\isasymRightarrow}\ String{\isachardoublequoteclose}\isanewline}%
\SNIP{definition:dotBrakeCaliper---1}{%
\ \ \ \ \ \ \ \ \ \ \ \ \ \ {\isacharparenleft}{\kern0pt}{\isachardoublequoteopen}{\isacharparenleft}{\kern0pt}{\isadigit{1}}{\isacharparenleft}{\kern0pt}{\isacharunderscore}{\kern0pt}{\isacharparenright}{\kern0pt}{\isachardot}{\kern0pt}id\isactrlsub B\isactrlsub r\isactrlsub a\isactrlsub k\isactrlsub e\isactrlsub C\isactrlsub a\isactrlsub l\isactrlsub i\isactrlsub p\isactrlsub e\isactrlsub r{\isacharparenright}{\kern0pt}{\isachardoublequoteclose}\ {\isadigit{5}}{\isadigit{0}}{\isacharparenright}{\kern0pt}\ \isakeywordTWO{where}\isanewline}%
\SNIP{definition:dotBrakeCaliper---2}{%
\ \ {\isachardoublequoteopen}{\isacharparenleft}{\kern0pt}X{\isacharparenright}{\kern0pt}{\isachardot}{\kern0pt}id\isactrlsub B\isactrlsub r\isactrlsub a\isactrlsub k\isactrlsub e\isactrlsub C\isactrlsub a\isactrlsub l\isactrlsub i\isactrlsub p\isactrlsub e\isactrlsub r\ {\isasymequiv}\ eval{\isacharunderscore}{\kern0pt}extract\ X\isanewline}%
\SNIP{definition:dotBrakeCaliper---3}{%
\ \ \ \ \ \ \ \ \ \ \ \ \ \ \ \ \ \ \ \ \ \ \ \ {\isacharparenleft}{\kern0pt}deref{\isacharunderscore}{\kern0pt}oid\isactrlsub B\isactrlsub r\isactrlsub a\isactrlsub k\isactrlsub e\isactrlsub C\isactrlsub a\isactrlsub l\isactrlsub i\isactrlsub p\isactrlsub e\isactrlsub r\ post\isactrlsub s\isactrlsub t\isactrlsub a\isactrlsub t\isactrlsub e\isanewline}%
\SNIP{definition:dotBrakeCaliper---4}{%
\ \ \ \ \ \ \ \ \ \ \ \ \ \ \ \ \ \ \ \ \ \ \ \ \ \ {\isacharparenleft}{\kern0pt}select\isactrlsub B\isactrlsub r\isactrlsub a\isactrlsub k\isactrlsub e\isactrlsub C\isactrlsub a\isactrlsub l\isactrlsub i\isactrlsub p\isactrlsub e\isactrlsub r{\isasymI}{\isasymD}\ reconst\isactrlsub {\isasymT}\isactrlsub {\isacharunderscore}{\kern0pt}\isactrlsub b\isactrlsub a\isactrlsub s\isactrlsub e{\isacharparenright}{\kern0pt}{\isacharparenright}{\kern0pt}{\isachardoublequoteclose}}%
\SNIP{definition:deref-assocs2----------0}{%
\setisabellecontext{Brake{\isacharunderscore}{\kern0pt}System}%
\isakeywordONE{definition}\isamarkupfalse%
\ deref{\isacharunderscore}{\kern0pt}assocs\isactrlsub {\isadigit{2}}{\isasymB}{\isasymR}{\isasymA}{\isasymK}{\isasymE}{\isasymP}{\isasymA}{\isasymD}{\isasymS}\ {\isacharcolon}{\kern0pt}{\isacharcolon}{\kern0pt}\ {\isachardoublequoteopen}{\isacharparenleft}{\kern0pt}{\isacharparenleft}{\kern0pt}{\isasymAA}{\isacharcomma}{\kern0pt}\ {\isasymAA}\ state{\isacharparenright}{\kern0pt}\ val{\isacharparenright}{\kern0pt}\ {\isasymRightarrow}\isanewline}%
\SNIP{definition:deref-assocs2----------1}{%
\ \ \ \ \ \ \ \ \ \ \ \ \ \ \ \ \ \ \ \ \ \ \ \ \ \ \ \ \ \ \ \ \ \ \ \ \ \ \ \ \ \ \ \ {\isacharparenleft}{\kern0pt}oid\ list\ {\isasymRightarrow}\ {\isacharparenleft}{\kern0pt}{\isasymAA}{\isacharcomma}{\kern0pt}\ {\isacharprime}{\kern0pt}a{\isacharcolon}{\kern0pt}{\isacharcolon}{\kern0pt}null{\isacharparenright}{\kern0pt}\ val{\isacharparenright}{\kern0pt}\ {\isasymRightarrow}\isanewline}%
\SNIP{definition:deref-assocs2----------2}{%
\ \ \ \ \ \ \ \ \ \ \ \ \ \ \ \ \ \ \ \ \ \ \ \ \ \ \ \ \ \ \ \ \ \ \ \ \ \ \ \ \ \ \ \ {\isasymT}\isactrlsub B\isactrlsub r\isactrlsub a\isactrlsub k\isactrlsub e\isactrlsub C\isactrlsub a\isactrlsub l\isactrlsub i\isactrlsub p\isactrlsub e\isactrlsub r\ {\isasymRightarrow}\ {\isacharparenleft}{\kern0pt}{\isasymAA}{\isacharcomma}{\kern0pt}\ {\isacharprime}{\kern0pt}a{\isacharparenright}{\kern0pt}\ val{\isachardoublequoteclose}\ \isakeywordTWO{where}\isanewline}%
\SNIP{definition:deref-assocs2----------3}{%
\ \ {\isachardoublequoteopen}deref{\isacharunderscore}{\kern0pt}assocs\isactrlsub {\isadigit{2}}{\isasymB}{\isasymR}{\isasymA}{\isasymK}{\isasymE}{\isasymP}{\isasymA}{\isasymD}{\isasymS}\ fst\isactrlsub s\isactrlsub n\isactrlsub d\ f\ {\isasymequiv}\ {\isacharparenleft}{\kern0pt}{\isasymlambda}\ mk\isactrlsub B\isactrlsub r\isactrlsub a\isactrlsub k\isactrlsub e\isactrlsub C\isactrlsub a\isactrlsub l\isactrlsub i\isactrlsub p\isactrlsub e\isactrlsub r\ {\isacharparenleft}{\kern0pt}oid{\isacharcolon}{\kern0pt}{\isacharcolon}{\kern0pt}oid{\isacharparenright}{\kern0pt}\isanewline}%
\SNIP{definition:deref-assocs2----------4}{%
\ \ \ \ \ \ \ \ \ \ {\isacharparenleft}{\kern0pt}{\isacharunderscore}{\kern0pt}{\isacharcolon}{\kern0pt}{\isacharcolon}{\kern0pt}{\isasymlangle}string{\isasymrangle}\isactrlsub {\isasymbottom}{\isacharparenright}{\kern0pt}\ {\isacharparenleft}{\kern0pt}{\isacharunderscore}{\kern0pt}{\isacharcolon}{\kern0pt}{\isacharcolon}{\kern0pt}{\isasymlangle}int{\isasymrangle}\isactrlsub {\isasymbottom}{\isacharparenright}{\kern0pt}\ {\isacharparenleft}{\kern0pt}{\isacharunderscore}{\kern0pt}{\isacharcolon}{\kern0pt}{\isacharcolon}{\kern0pt}{\isasymlangle}string{\isasymrangle}\isactrlsub {\isasymbottom}{\isacharparenright}{\kern0pt}\ {\isacharparenleft}{\kern0pt}{\isacharunderscore}{\kern0pt}{\isacharcolon}{\kern0pt}{\isacharcolon}{\kern0pt}{\isasymlangle}string{\isasymrangle}\isactrlsub {\isasymbottom}{\isacharparenright}{\kern0pt}\isanewline}%
\SNIP{definition:deref-assocs2----------5}{%
\ \ \ \ \ \ \ \ \ \ {\isacharparenleft}{\kern0pt}{\isacharunderscore}{\kern0pt}{\isacharcolon}{\kern0pt}{\isacharcolon}{\kern0pt}{\isasymlangle}int{\isasymrangle}\isactrlsub {\isasymbottom}{\isacharparenright}{\kern0pt}\ {\isacharparenleft}{\kern0pt}{\isacharunderscore}{\kern0pt}{\isacharcolon}{\kern0pt}{\isacharcolon}{\kern0pt}{\isasymlangle}int{\isasymrangle}\isactrlsub {\isasymbottom}{\isacharparenright}{\kern0pt}\ {\isasymRightarrow}\isanewline}%
\SNIP{definition:deref-assocs2----------6}{%
\ \ \ \ \ \ deref{\isacharunderscore}{\kern0pt}assocs\ fst\isactrlsub s\isactrlsub n\isactrlsub d\ switch\isactrlsub {\isadigit{2}}{\isacharunderscore}{\kern0pt}{\isadigit{1}}\ oid\isactrlsub B\isactrlsub r\isactrlsub a\isactrlsub k\isactrlsub e\isactrlsub C\isactrlsub a\isactrlsub l\isactrlsub i\isactrlsub p\isactrlsub e\isactrlsub r{\isasymB}{\isasymR}{\isasymA}{\isasymK}{\isasymE}{\isasymP}{\isasymA}{\isasymD}{\isasymS}\ f\ oid{\isacharparenright}{\kern0pt}{\isachardoublequoteclose}}%
\SNIP{text:d3e78a-0}{%
\setisabellecontext{Brake{\isacharunderscore}{\kern0pt}System}%
Accessor for BrakeCaliper's association {\isasymB}{\isasymR}{\isasymA}{\isasymK}{\isasymE}{\isasymP}{\isasymA}{\isasymD}{\isasymS} to BrakePad\isamarkuptrue%
}%
\SNIP{definition:dotBrakeCaliper----------0}{%
\setisabellecontext{Brake{\isacharunderscore}{\kern0pt}System}%
\isakeywordONE{definition}\isamarkupfalse%
\ dot\isactrlsub B\isactrlsub r\isactrlsub a\isactrlsub k\isactrlsub e\isactrlsub C\isactrlsub a\isactrlsub l\isactrlsub i\isactrlsub p\isactrlsub e\isactrlsub r{\isasymB}{\isasymR}{\isasymA}{\isasymK}{\isasymE}{\isasymP}{\isasymA}{\isasymD}{\isasymS}\ {\isacharcolon}{\kern0pt}{\isacharcolon}{\kern0pt}\ {\isachardoublequoteopen}BrakeCaliper\ {\isasymRightarrow}\ Set{\isacharunderscore}{\kern0pt}BrakePad{\isachardoublequoteclose}\isanewline}%
\SNIP{definition:dotBrakeCaliper----------1}{%
\ \ \ \ \ \ \ \ \ \ \ \ \ \ {\isacharparenleft}{\kern0pt}{\isachardoublequoteopen}{\isacharparenleft}{\kern0pt}{\isadigit{1}}{\isacharparenleft}{\kern0pt}{\isacharunderscore}{\kern0pt}{\isacharparenright}{\kern0pt}{\isachardot}{\kern0pt}brakePads{\isacharparenright}{\kern0pt}{\isachardoublequoteclose}\ {\isadigit{5}}{\isadigit{0}}{\isacharparenright}{\kern0pt}\ \isakeywordTWO{where}\isanewline}%
\SNIP{definition:dotBrakeCaliper----------2}{%
\ \ {\isachardoublequoteopen}{\isacharparenleft}{\kern0pt}X{\isacharparenright}{\kern0pt}{\isachardot}{\kern0pt}brakePads\ {\isasymequiv}\ eval{\isacharunderscore}{\kern0pt}extract\ X\isanewline}%
\SNIP{definition:dotBrakeCaliper----------3}{%
\ \ \ \ \ \ \ \ \ \ \ \ \ \ \ \ \ \ \ \ {\isacharparenleft}{\kern0pt}deref{\isacharunderscore}{\kern0pt}oid\isactrlsub B\isactrlsub r\isactrlsub a\isactrlsub k\isactrlsub e\isactrlsub C\isactrlsub a\isactrlsub l\isactrlsub i\isactrlsub p\isactrlsub e\isactrlsub r\ post\isactrlsub s\isactrlsub t\isactrlsub a\isactrlsub t\isactrlsub e\isanewline}%
\SNIP{definition:dotBrakeCaliper----------4}{%
\ \ \ \ \ \ \ \ \ \ \ \ \ \ \ \ \ \ \ \ \ \ {\isacharparenleft}{\kern0pt}deref{\isacharunderscore}{\kern0pt}assocs\isactrlsub {\isadigit{2}}{\isasymB}{\isasymR}{\isasymA}{\isasymK}{\isasymE}{\isasymP}{\isasymA}{\isasymD}{\isasymS}\ post\isactrlsub s\isactrlsub t\isactrlsub a\isactrlsub t\isactrlsub e\isanewline}%
\SNIP{definition:dotBrakeCaliper----------5}{%
\ \ \ \ \ \ \ \ \ \ \ \ \ \ \ \ \ \ \ \ \ \ \ \ {\isacharparenleft}{\kern0pt}select\isactrlsub B\isactrlsub r\isactrlsub a\isactrlsub k\isactrlsub e\isactrlsub C\isactrlsub a\isactrlsub l\isactrlsub i\isactrlsub p\isactrlsub e\isactrlsub r{\isasymB}{\isasymR}{\isasymA}{\isasymK}{\isasymE}{\isasymP}{\isasymA}{\isasymD}{\isasymS}\ {\isacharparenleft}{\kern0pt}deref{\isacharunderscore}{\kern0pt}oid\isactrlsub B\isactrlsub r\isactrlsub a\isactrlsub k\isactrlsub e\isactrlsub P\isactrlsub a\isactrlsub d\ post\isactrlsub s\isactrlsub t\isactrlsub a\isactrlsub t\isactrlsub e{\isacharparenright}{\kern0pt}{\isacharparenright}{\kern0pt}{\isacharparenright}{\kern0pt}{\isacharparenright}{\kern0pt}{\isachardoublequoteclose}}%
\SNIP{definition:dotBrakeCaliper-------------------0}{%
\setisabellecontext{Brake{\isacharunderscore}{\kern0pt}System}%
\isakeywordONE{definition}\isamarkupfalse%
\ dot\isactrlsub B\isactrlsub r\isactrlsub a\isactrlsub k\isactrlsub e\isactrlsub C\isactrlsub a\isactrlsub l\isactrlsub i\isactrlsub p\isactrlsub e\isactrlsub r{\isasymP}{\isasymI}{\isasymS}{\isasymT}{\isasymO}{\isasymN}{\isasymD}{\isasymI}{\isasymA}{\isasymM}{\isasymE}{\isasymT}{\isasymE}{\isasymR}{\isasymI}{\isasymN}{\isasymM}{\isasymM}\ {\isacharcolon}{\kern0pt}{\isacharcolon}{\kern0pt}\isanewline}%
\SNIP{definition:dotBrakeCaliper-------------------1}{%
\ \ {\isachardoublequoteopen}BrakeCaliper\ {\isasymRightarrow}\ Integer{\isachardoublequoteclose}\isanewline}%
\SNIP{definition:dotBrakeCaliper-------------------2}{%
\ \ \ \ \ \ \ \ \ \ \ \ \ \ {\isacharparenleft}{\kern0pt}{\isachardoublequoteopen}{\isacharparenleft}{\kern0pt}{\isadigit{1}}{\isacharparenleft}{\kern0pt}{\isacharunderscore}{\kern0pt}{\isacharparenright}{\kern0pt}{\isachardot}{\kern0pt}pistonDiameterInMM\isactrlsub B\isactrlsub r\isactrlsub a\isactrlsub k\isactrlsub e\isactrlsub C\isactrlsub a\isactrlsub l\isactrlsub i\isactrlsub p\isactrlsub e\isactrlsub r{\isacharparenright}{\kern0pt}{\isachardoublequoteclose}\ {\isadigit{5}}{\isadigit{0}}{\isacharparenright}{\kern0pt}\ \isakeywordTWO{where}\isanewline}%
\SNIP{definition:dotBrakeCaliper-------------------3}{%
\ \ {\isachardoublequoteopen}{\isacharparenleft}{\kern0pt}X{\isacharparenright}{\kern0pt}{\isachardot}{\kern0pt}pistonDiameterInMM\isactrlsub B\isactrlsub r\isactrlsub a\isactrlsub k\isactrlsub e\isactrlsub C\isactrlsub a\isactrlsub l\isactrlsub i\isactrlsub p\isactrlsub e\isactrlsub r\ {\isasymequiv}\ eval{\isacharunderscore}{\kern0pt}extract\ X\isanewline}%
\SNIP{definition:dotBrakeCaliper-------------------4}{%
\ \ \ \ \ \ \ \ \ \ \ \ \ \ \ \ \ \ \ \ \ \ \ \ {\isacharparenleft}{\kern0pt}deref{\isacharunderscore}{\kern0pt}oid\isactrlsub B\isactrlsub r\isactrlsub a\isactrlsub k\isactrlsub e\isactrlsub C\isactrlsub a\isactrlsub l\isactrlsub i\isactrlsub p\isactrlsub e\isactrlsub r\ post\isactrlsub s\isactrlsub t\isactrlsub a\isactrlsub t\isactrlsub e\isanewline}%
\SNIP{definition:dotBrakeCaliper-------------------5}{%
\ \ \ \ \ \ \ \ \ \ \ \ \ \ \ \ \ \ \ \ \ \ \ \ \ \ {\isacharparenleft}{\kern0pt}select\isactrlsub B\isactrlsub r\isactrlsub a\isactrlsub k\isactrlsub e\isactrlsub C\isactrlsub a\isactrlsub l\isactrlsub i\isactrlsub p\isactrlsub e\isactrlsub r{\isasymP}{\isasymI}{\isasymS}{\isasymT}{\isasymO}{\isasymN}{\isasymD}{\isasymI}{\isasymA}{\isasymM}{\isasymE}{\isasymT}{\isasymE}{\isasymR}{\isasymI}{\isasymN}{\isasymM}{\isasymM}\isanewline}%
\SNIP{definition:dotBrakeCaliper-------------------6}{%
\ \ \ \ \ \ \ \ \ \ \ \ \ \ \ \ \ \ \ \ \ \ \ \ \ \ \ \ reconst\isactrlsub {\isasymT}\isactrlsub {\isacharunderscore}{\kern0pt}\isactrlsub b\isactrlsub a\isactrlsub s\isactrlsub e{\isacharparenright}{\kern0pt}{\isacharparenright}{\kern0pt}{\isachardoublequoteclose}}%
\SNIP{definition:dotBrakeCaliper-----------------------0}{%
\setisabellecontext{Brake{\isacharunderscore}{\kern0pt}System}%
\isakeywordONE{definition}\isamarkupfalse%
\ dot\isactrlsub B\isactrlsub r\isactrlsub a\isactrlsub k\isactrlsub e\isactrlsub C\isactrlsub a\isactrlsub l\isactrlsub i\isactrlsub p\isactrlsub e\isactrlsub r{\isasymB}{\isasymR}{\isasymA}{\isasymK}{\isasymE}{\isasymD}{\isasymI}{\isasymS}{\isasymK}{\isasymT}{\isasymH}{\isasymI}{\isasymC}{\isasymK}{\isasymN}{\isasymE}{\isasymS}{\isasymS}{\isasymI}{\isasymN}{\isasymM}{\isasymM}\ {\isacharcolon}{\kern0pt}{\isacharcolon}{\kern0pt}\isanewline}%
\SNIP{definition:dotBrakeCaliper-----------------------1}{%
\ \ {\isachardoublequoteopen}BrakeCaliper\ {\isasymRightarrow}\ Integer{\isachardoublequoteclose}\isanewline}%
\SNIP{definition:dotBrakeCaliper-----------------------2}{%
\ \ \ \ \ \ \ \ \ \ \ \ \ \ {\isacharparenleft}{\kern0pt}{\isachardoublequoteopen}{\isacharparenleft}{\kern0pt}{\isadigit{1}}{\isacharparenleft}{\kern0pt}{\isacharunderscore}{\kern0pt}{\isacharparenright}{\kern0pt}{\isachardot}{\kern0pt}brakeDiskThicknessInMM\isactrlsub B\isactrlsub r\isactrlsub a\isactrlsub k\isactrlsub e\isactrlsub C\isactrlsub a\isactrlsub l\isactrlsub i\isactrlsub p\isactrlsub e\isactrlsub r{\isacharparenright}{\kern0pt}{\isachardoublequoteclose}\ {\isadigit{5}}{\isadigit{0}}{\isacharparenright}{\kern0pt}\ \isakeywordTWO{where}\isanewline}%
\SNIP{definition:dotBrakeCaliper-----------------------3}{%
\ \ {\isachardoublequoteopen}{\isacharparenleft}{\kern0pt}X{\isacharparenright}{\kern0pt}{\isachardot}{\kern0pt}brakeDiskThicknessInMM\isactrlsub B\isactrlsub r\isactrlsub a\isactrlsub k\isactrlsub e\isactrlsub C\isactrlsub a\isactrlsub l\isactrlsub i\isactrlsub p\isactrlsub e\isactrlsub r\ {\isasymequiv}\ eval{\isacharunderscore}{\kern0pt}extract\ X\isanewline}%
\SNIP{definition:dotBrakeCaliper-----------------------4}{%
\ \ \ \ \ \ \ \ \ \ \ \ \ \ \ \ \ \ \ \ \ \ \ \ {\isacharparenleft}{\kern0pt}deref{\isacharunderscore}{\kern0pt}oid\isactrlsub B\isactrlsub r\isactrlsub a\isactrlsub k\isactrlsub e\isactrlsub C\isactrlsub a\isactrlsub l\isactrlsub i\isactrlsub p\isactrlsub e\isactrlsub r\ post\isactrlsub s\isactrlsub t\isactrlsub a\isactrlsub t\isactrlsub e\isanewline}%
\SNIP{definition:dotBrakeCaliper-----------------------5}{%
\ \ \ \ \ \ \ \ \ \ \ \ \ \ \ \ \ \ \ \ \ \ \ \ \ \ {\isacharparenleft}{\kern0pt}select\isactrlsub B\isactrlsub r\isactrlsub a\isactrlsub k\isactrlsub e\isactrlsub C\isactrlsub a\isactrlsub l\isactrlsub i\isactrlsub p\isactrlsub e\isactrlsub r{\isasymB}{\isasymR}{\isasymA}{\isasymK}{\isasymE}{\isasymD}{\isasymI}{\isasymS}{\isasymK}{\isasymT}{\isasymH}{\isasymI}{\isasymC}{\isasymK}{\isasymN}{\isasymE}{\isasymS}{\isasymS}{\isasymI}{\isasymN}{\isasymM}{\isasymM}\isanewline}%
\SNIP{definition:dotBrakeCaliper-----------------------6}{%
\ \ \ \ \ \ \ \ \ \ \ \ \ \ \ \ \ \ \ \ \ \ \ \ \ \ \ \ reconst\isactrlsub {\isasymT}\isactrlsub {\isacharunderscore}{\kern0pt}\isactrlsub b\isactrlsub a\isactrlsub s\isactrlsub e{\isacharparenright}{\kern0pt}{\isacharparenright}{\kern0pt}{\isachardoublequoteclose}}%
\SNIP{definition:dotBrakeCaliper------------------at-pre-0}{%
\setisabellecontext{Brake{\isacharunderscore}{\kern0pt}System}%
\isakeywordONE{definition}\isamarkupfalse%
\ dot\isactrlsub B\isactrlsub r\isactrlsub a\isactrlsub k\isactrlsub e\isactrlsub C\isactrlsub a\isactrlsub l\isactrlsub i\isactrlsub p\isactrlsub e\isactrlsub r{\isasymS}{\isasymP}{\isasymE}{\isasymC}{\isasymI}{\isasymF}{\isasymI}{\isasymC}{\isasymA}{\isasymT}{\isasymI}{\isasymO}{\isasymN}{\isasymT}{\isasymY}{\isasymP}{\isasymE}{\isacharunderscore}{\kern0pt}at{\isacharunderscore}{\kern0pt}pre\ {\isacharcolon}{\kern0pt}{\isacharcolon}{\kern0pt}\isanewline}%
\SNIP{definition:dotBrakeCaliper------------------at-pre-1}{%
\ \ {\isachardoublequoteopen}BrakeCaliper\ {\isasymRightarrow}\ String{\isachardoublequoteclose}\isanewline}%
\SNIP{definition:dotBrakeCaliper------------------at-pre-2}{%
\ \ \ \ \ \ \ \ \ \ \ \ \ \ {\isacharparenleft}{\kern0pt}{\isachardoublequoteopen}{\isacharparenleft}{\kern0pt}{\isadigit{1}}{\isacharparenleft}{\kern0pt}{\isacharunderscore}{\kern0pt}{\isacharparenright}{\kern0pt}{\isachardot}{\kern0pt}specificationType\isactrlsub B\isactrlsub r\isactrlsub a\isactrlsub k\isactrlsub e\isactrlsub C\isactrlsub a\isactrlsub l\isactrlsub i\isactrlsub p\isactrlsub e\isactrlsub r{\isacharat}{\kern0pt}pre{\isacharparenright}{\kern0pt}{\isachardoublequoteclose}\ {\isadigit{5}}{\isadigit{0}}{\isacharparenright}{\kern0pt}\ \isakeywordTWO{where}\isanewline}%
\SNIP{definition:dotBrakeCaliper------------------at-pre-3}{%
\ \ {\isachardoublequoteopen}{\isacharparenleft}{\kern0pt}X{\isacharparenright}{\kern0pt}{\isachardot}{\kern0pt}specificationType\isactrlsub B\isactrlsub r\isactrlsub a\isactrlsub k\isactrlsub e\isactrlsub C\isactrlsub a\isactrlsub l\isactrlsub i\isactrlsub p\isactrlsub e\isactrlsub r{\isacharat}{\kern0pt}pre\ {\isasymequiv}\ eval{\isacharunderscore}{\kern0pt}extract\ X\isanewline}%
\SNIP{definition:dotBrakeCaliper------------------at-pre-4}{%
\ \ \ \ \ \ \ \ \ \ \ \ \ \ \ \ \ \ \ \ \ \ \ \ {\isacharparenleft}{\kern0pt}deref{\isacharunderscore}{\kern0pt}oid\isactrlsub B\isactrlsub r\isactrlsub a\isactrlsub k\isactrlsub e\isactrlsub C\isactrlsub a\isactrlsub l\isactrlsub i\isactrlsub p\isactrlsub e\isactrlsub r\ pre\isactrlsub s\isactrlsub t\isactrlsub a\isactrlsub t\isactrlsub e\isanewline}%
\SNIP{definition:dotBrakeCaliper------------------at-pre-5}{%
\ \ \ \ \ \ \ \ \ \ \ \ \ \ \ \ \ \ \ \ \ \ \ \ \ \ {\isacharparenleft}{\kern0pt}select\isactrlsub B\isactrlsub r\isactrlsub a\isactrlsub k\isactrlsub e\isactrlsub C\isactrlsub a\isactrlsub l\isactrlsub i\isactrlsub p\isactrlsub e\isactrlsub r{\isasymS}{\isasymP}{\isasymE}{\isasymC}{\isasymI}{\isasymF}{\isasymI}{\isasymC}{\isasymA}{\isasymT}{\isasymI}{\isasymO}{\isasymN}{\isasymT}{\isasymY}{\isasymP}{\isasymE}\ reconst\isactrlsub {\isasymT}\isactrlsub {\isacharunderscore}{\kern0pt}\isactrlsub b\isactrlsub a\isactrlsub s\isactrlsub e{\isacharparenright}{\kern0pt}{\isacharparenright}{\kern0pt}{\isachardoublequoteclose}}%
\SNIP{definition:dotBrakeCaliper-----------at-pre-0}{%
\setisabellecontext{Brake{\isacharunderscore}{\kern0pt}System}%
\isakeywordONE{definition}\isamarkupfalse%
\ dot\isactrlsub B\isactrlsub r\isactrlsub a\isactrlsub k\isactrlsub e\isactrlsub C\isactrlsub a\isactrlsub l\isactrlsub i\isactrlsub p\isactrlsub e\isactrlsub r{\isasymO}{\isasymE}{\isasymM}{\isacharunderscore}{\kern0pt}{\isasymN}{\isasymU}{\isasymM}{\isasymB}{\isasymE}{\isasymR}{\isacharunderscore}{\kern0pt}at{\isacharunderscore}{\kern0pt}pre\ {\isacharcolon}{\kern0pt}{\isacharcolon}{\kern0pt}\isanewline}%
\SNIP{definition:dotBrakeCaliper-----------at-pre-1}{%
\ \ {\isachardoublequoteopen}BrakeCaliper\ {\isasymRightarrow}\ Integer{\isachardoublequoteclose}\isanewline}%
\SNIP{definition:dotBrakeCaliper-----------at-pre-2}{%
\ \ \ \ \ \ \ \ \ \ \ \ \ \ {\isacharparenleft}{\kern0pt}{\isachardoublequoteopen}{\isacharparenleft}{\kern0pt}{\isadigit{1}}{\isacharparenleft}{\kern0pt}{\isacharunderscore}{\kern0pt}{\isacharparenright}{\kern0pt}{\isachardot}{\kern0pt}OEM{\isacharprime}{\kern0pt}{\isacharunderscore}{\kern0pt}number\isactrlsub B\isactrlsub r\isactrlsub a\isactrlsub k\isactrlsub e\isactrlsub C\isactrlsub a\isactrlsub l\isactrlsub i\isactrlsub p\isactrlsub e\isactrlsub r{\isacharat}{\kern0pt}pre{\isacharparenright}{\kern0pt}{\isachardoublequoteclose}\ {\isadigit{5}}{\isadigit{0}}{\isacharparenright}{\kern0pt}\ \isakeywordTWO{where}\isanewline}%
\SNIP{definition:dotBrakeCaliper-----------at-pre-3}{%
\ \ {\isachardoublequoteopen}{\isacharparenleft}{\kern0pt}X{\isacharparenright}{\kern0pt}{\isachardot}{\kern0pt}OEM{\isacharunderscore}{\kern0pt}number\isactrlsub B\isactrlsub r\isactrlsub a\isactrlsub k\isactrlsub e\isactrlsub C\isactrlsub a\isactrlsub l\isactrlsub i\isactrlsub p\isactrlsub e\isactrlsub r{\isacharat}{\kern0pt}pre\ {\isasymequiv}\ eval{\isacharunderscore}{\kern0pt}extract\ X\isanewline}%
\SNIP{definition:dotBrakeCaliper-----------at-pre-4}{%
\ \ \ \ \ \ \ \ \ \ \ \ \ \ \ \ \ \ \ \ \ \ \ \ {\isacharparenleft}{\kern0pt}deref{\isacharunderscore}{\kern0pt}oid\isactrlsub B\isactrlsub r\isactrlsub a\isactrlsub k\isactrlsub e\isactrlsub C\isactrlsub a\isactrlsub l\isactrlsub i\isactrlsub p\isactrlsub e\isactrlsub r\ pre\isactrlsub s\isactrlsub t\isactrlsub a\isactrlsub t\isactrlsub e\isanewline}%
\SNIP{definition:dotBrakeCaliper-----------at-pre-5}{%
\ \ \ \ \ \ \ \ \ \ \ \ \ \ \ \ \ \ \ \ \ \ \ \ \ \ {\isacharparenleft}{\kern0pt}select\isactrlsub B\isactrlsub r\isactrlsub a\isactrlsub k\isactrlsub e\isactrlsub C\isactrlsub a\isactrlsub l\isactrlsub i\isactrlsub p\isactrlsub e\isactrlsub r{\isasymO}{\isasymE}{\isasymM}{\isacharunderscore}{\kern0pt}{\isasymN}{\isasymU}{\isasymM}{\isasymB}{\isasymE}{\isasymR}\ reconst\isactrlsub {\isasymT}\isactrlsub {\isacharunderscore}{\kern0pt}\isactrlsub b\isactrlsub a\isactrlsub s\isactrlsub e{\isacharparenright}{\kern0pt}{\isacharparenright}{\kern0pt}{\isachardoublequoteclose}}%
\SNIP{definition:dotBrakeCaliper----------------at-pre-0}{%
\setisabellecontext{Brake{\isacharunderscore}{\kern0pt}System}%
\isakeywordONE{definition}\isamarkupfalse%
\ dot\isactrlsub B\isactrlsub r\isactrlsub a\isactrlsub k\isactrlsub e\isactrlsub C\isactrlsub a\isactrlsub l\isactrlsub i\isactrlsub p\isactrlsub e\isactrlsub r{\isasymF}{\isasymI}{\isasymT}{\isasymT}{\isasymI}{\isasymN}{\isasymG}{\isasymP}{\isasymO}{\isasymS}{\isasymI}{\isasymT}{\isasymI}{\isasymO}{\isasymN}{\isacharunderscore}{\kern0pt}at{\isacharunderscore}{\kern0pt}pre\ {\isacharcolon}{\kern0pt}{\isacharcolon}{\kern0pt}\isanewline}%
\SNIP{definition:dotBrakeCaliper----------------at-pre-1}{%
\ \ {\isachardoublequoteopen}BrakeCaliper\ {\isasymRightarrow}\ String{\isachardoublequoteclose}\isanewline}%
\SNIP{definition:dotBrakeCaliper----------------at-pre-2}{%
\ \ \ \ \ \ \ \ \ \ \ \ \ \ {\isacharparenleft}{\kern0pt}{\isachardoublequoteopen}{\isacharparenleft}{\kern0pt}{\isadigit{1}}{\isacharparenleft}{\kern0pt}{\isacharunderscore}{\kern0pt}{\isacharparenright}{\kern0pt}{\isachardot}{\kern0pt}fittingPosition\isactrlsub B\isactrlsub r\isactrlsub a\isactrlsub k\isactrlsub e\isactrlsub C\isactrlsub a\isactrlsub l\isactrlsub i\isactrlsub p\isactrlsub e\isactrlsub r{\isacharat}{\kern0pt}pre{\isacharparenright}{\kern0pt}{\isachardoublequoteclose}\ {\isadigit{5}}{\isadigit{0}}{\isacharparenright}{\kern0pt}\ \isakeywordTWO{where}\isanewline}%
\SNIP{definition:dotBrakeCaliper----------------at-pre-3}{%
\ \ {\isachardoublequoteopen}{\isacharparenleft}{\kern0pt}X{\isacharparenright}{\kern0pt}{\isachardot}{\kern0pt}fittingPosition\isactrlsub B\isactrlsub r\isactrlsub a\isactrlsub k\isactrlsub e\isactrlsub C\isactrlsub a\isactrlsub l\isactrlsub i\isactrlsub p\isactrlsub e\isactrlsub r{\isacharat}{\kern0pt}pre\ {\isasymequiv}\ eval{\isacharunderscore}{\kern0pt}extract\ X\isanewline}%
\SNIP{definition:dotBrakeCaliper----------------at-pre-4}{%
\ \ \ \ \ \ \ \ \ \ \ \ \ \ \ \ \ \ \ \ \ \ \ \ {\isacharparenleft}{\kern0pt}deref{\isacharunderscore}{\kern0pt}oid\isactrlsub B\isactrlsub r\isactrlsub a\isactrlsub k\isactrlsub e\isactrlsub C\isactrlsub a\isactrlsub l\isactrlsub i\isactrlsub p\isactrlsub e\isactrlsub r\ pre\isactrlsub s\isactrlsub t\isactrlsub a\isactrlsub t\isactrlsub e\isanewline}%
\SNIP{definition:dotBrakeCaliper----------------at-pre-5}{%
\ \ \ \ \ \ \ \ \ \ \ \ \ \ \ \ \ \ \ \ \ \ \ \ \ \ {\isacharparenleft}{\kern0pt}select\isactrlsub B\isactrlsub r\isactrlsub a\isactrlsub k\isactrlsub e\isactrlsub C\isactrlsub a\isactrlsub l\isactrlsub i\isactrlsub p\isactrlsub e\isactrlsub r{\isasymF}{\isasymI}{\isasymT}{\isasymT}{\isasymI}{\isasymN}{\isasymG}{\isasymP}{\isasymO}{\isasymS}{\isasymI}{\isasymT}{\isasymI}{\isasymO}{\isasymN}\ reconst\isactrlsub {\isasymT}\isactrlsub {\isacharunderscore}{\kern0pt}\isactrlsub b\isactrlsub a\isactrlsub s\isactrlsub e{\isacharparenright}{\kern0pt}{\isacharparenright}{\kern0pt}{\isachardoublequoteclose}}%
\SNIP{definition:dotBrakeCaliper---at-pre-0}{%
\setisabellecontext{Brake{\isacharunderscore}{\kern0pt}System}%
\isakeywordONE{definition}\isamarkupfalse%
\ dot\isactrlsub B\isactrlsub r\isactrlsub a\isactrlsub k\isactrlsub e\isactrlsub C\isactrlsub a\isactrlsub l\isactrlsub i\isactrlsub p\isactrlsub e\isactrlsub r{\isasymI}{\isasymD}{\isacharunderscore}{\kern0pt}at{\isacharunderscore}{\kern0pt}pre\ {\isacharcolon}{\kern0pt}{\isacharcolon}{\kern0pt}\ {\isachardoublequoteopen}BrakeCaliper\ {\isasymRightarrow}\ String{\isachardoublequoteclose}\isanewline}%
\SNIP{definition:dotBrakeCaliper---at-pre-1}{%
\ \ \ \ \ \ \ \ \ \ \ \ \ \ {\isacharparenleft}{\kern0pt}{\isachardoublequoteopen}{\isacharparenleft}{\kern0pt}{\isadigit{1}}{\isacharparenleft}{\kern0pt}{\isacharunderscore}{\kern0pt}{\isacharparenright}{\kern0pt}{\isachardot}{\kern0pt}id\isactrlsub B\isactrlsub r\isactrlsub a\isactrlsub k\isactrlsub e\isactrlsub C\isactrlsub a\isactrlsub l\isactrlsub i\isactrlsub p\isactrlsub e\isactrlsub r{\isacharat}{\kern0pt}pre{\isacharparenright}{\kern0pt}{\isachardoublequoteclose}\ {\isadigit{5}}{\isadigit{0}}{\isacharparenright}{\kern0pt}\ \isakeywordTWO{where}\isanewline}%
\SNIP{definition:dotBrakeCaliper---at-pre-2}{%
\ \ {\isachardoublequoteopen}{\isacharparenleft}{\kern0pt}X{\isacharparenright}{\kern0pt}{\isachardot}{\kern0pt}id\isactrlsub B\isactrlsub r\isactrlsub a\isactrlsub k\isactrlsub e\isactrlsub C\isactrlsub a\isactrlsub l\isactrlsub i\isactrlsub p\isactrlsub e\isactrlsub r{\isacharat}{\kern0pt}pre\ {\isasymequiv}\ eval{\isacharunderscore}{\kern0pt}extract\ X\isanewline}%
\SNIP{definition:dotBrakeCaliper---at-pre-3}{%
\ \ \ \ \ \ \ \ \ \ \ \ \ \ \ \ \ \ \ \ \ \ \ \ {\isacharparenleft}{\kern0pt}deref{\isacharunderscore}{\kern0pt}oid\isactrlsub B\isactrlsub r\isactrlsub a\isactrlsub k\isactrlsub e\isactrlsub C\isactrlsub a\isactrlsub l\isactrlsub i\isactrlsub p\isactrlsub e\isactrlsub r\ pre\isactrlsub s\isactrlsub t\isactrlsub a\isactrlsub t\isactrlsub e\isanewline}%
\SNIP{definition:dotBrakeCaliper---at-pre-4}{%
\ \ \ \ \ \ \ \ \ \ \ \ \ \ \ \ \ \ \ \ \ \ \ \ \ \ {\isacharparenleft}{\kern0pt}select\isactrlsub B\isactrlsub r\isactrlsub a\isactrlsub k\isactrlsub e\isactrlsub C\isactrlsub a\isactrlsub l\isactrlsub i\isactrlsub p\isactrlsub e\isactrlsub r{\isasymI}{\isasymD}\ reconst\isactrlsub {\isasymT}\isactrlsub {\isacharunderscore}{\kern0pt}\isactrlsub b\isactrlsub a\isactrlsub s\isactrlsub e{\isacharparenright}{\kern0pt}{\isacharparenright}{\kern0pt}{\isachardoublequoteclose}}%
\SNIP{definition:dotBrakeCaliper----------at-pre-0}{%
\setisabellecontext{Brake{\isacharunderscore}{\kern0pt}System}%
\isakeywordONE{definition}\isamarkupfalse%
\ dot\isactrlsub B\isactrlsub r\isactrlsub a\isactrlsub k\isactrlsub e\isactrlsub C\isactrlsub a\isactrlsub l\isactrlsub i\isactrlsub p\isactrlsub e\isactrlsub r{\isasymB}{\isasymR}{\isasymA}{\isasymK}{\isasymE}{\isasymP}{\isasymA}{\isasymD}{\isasymS}{\isacharunderscore}{\kern0pt}at{\isacharunderscore}{\kern0pt}pre\ {\isacharcolon}{\kern0pt}{\isacharcolon}{\kern0pt}\ {\isachardoublequoteopen}BrakeCaliper\ {\isasymRightarrow}\ Set{\isacharunderscore}{\kern0pt}BrakePad{\isachardoublequoteclose}\isanewline}%
\SNIP{definition:dotBrakeCaliper----------at-pre-1}{%
\ \ \ \ \ \ \ \ \ \ \ \ \ \ {\isacharparenleft}{\kern0pt}{\isachardoublequoteopen}{\isacharparenleft}{\kern0pt}{\isadigit{1}}{\isacharparenleft}{\kern0pt}{\isacharunderscore}{\kern0pt}{\isacharparenright}{\kern0pt}{\isachardot}{\kern0pt}brakePads{\isacharat}{\kern0pt}pre{\isacharparenright}{\kern0pt}{\isachardoublequoteclose}\ {\isadigit{5}}{\isadigit{0}}{\isacharparenright}{\kern0pt}\ \isakeywordTWO{where}\isanewline}%
\SNIP{definition:dotBrakeCaliper----------at-pre-2}{%
\ \ {\isachardoublequoteopen}{\isacharparenleft}{\kern0pt}X{\isacharparenright}{\kern0pt}{\isachardot}{\kern0pt}brakePads{\isacharat}{\kern0pt}pre\ {\isasymequiv}\ eval{\isacharunderscore}{\kern0pt}extract\ X\isanewline}%
\SNIP{definition:dotBrakeCaliper----------at-pre-3}{%
\ \ \ \ \ \ \ \ \ \ \ \ \ \ \ \ \ \ \ \ \ \ \ \ {\isacharparenleft}{\kern0pt}deref{\isacharunderscore}{\kern0pt}oid\isactrlsub B\isactrlsub r\isactrlsub a\isactrlsub k\isactrlsub e\isactrlsub C\isactrlsub a\isactrlsub l\isactrlsub i\isactrlsub p\isactrlsub e\isactrlsub r\ pre\isactrlsub s\isactrlsub t\isactrlsub a\isactrlsub t\isactrlsub e\isanewline}%
\SNIP{definition:dotBrakeCaliper----------at-pre-4}{%
\ \ \ \ \ \ \ \ \ \ \ \ \ \ \ \ \ \ \ \ \ \ \ \ \ \ {\isacharparenleft}{\kern0pt}deref{\isacharunderscore}{\kern0pt}assocs\isactrlsub {\isadigit{2}}{\isasymB}{\isasymR}{\isasymA}{\isasymK}{\isasymE}{\isasymP}{\isasymA}{\isasymD}{\isasymS}\ pre\isactrlsub s\isactrlsub t\isactrlsub a\isactrlsub t\isactrlsub e\isanewline}%
\SNIP{definition:dotBrakeCaliper----------at-pre-5}{%
\ \ \ \ \ \ \ \ \ \ \ \ \ \ \ \ \ \ \ \ \ \ \ \ \ \ \ \ {\isacharparenleft}{\kern0pt}select\isactrlsub B\isactrlsub r\isactrlsub a\isactrlsub k\isactrlsub e\isactrlsub C\isactrlsub a\isactrlsub l\isactrlsub i\isactrlsub p\isactrlsub e\isactrlsub r{\isasymB}{\isasymR}{\isasymA}{\isasymK}{\isasymE}{\isasymP}{\isasymA}{\isasymD}{\isasymS}\isanewline}%
\SNIP{definition:dotBrakeCaliper----------at-pre-6}{%
\ \ \ \ \ \ \ \ \ \ \ \ \ \ \ \ \ \ \ \ \ \ \ \ \ \ \ \ \ \ {\isacharparenleft}{\kern0pt}deref{\isacharunderscore}{\kern0pt}oid\isactrlsub B\isactrlsub r\isactrlsub a\isactrlsub k\isactrlsub e\isactrlsub P\isactrlsub a\isactrlsub d\ pre\isactrlsub s\isactrlsub t\isactrlsub a\isactrlsub t\isactrlsub e{\isacharparenright}{\kern0pt}{\isacharparenright}{\kern0pt}{\isacharparenright}{\kern0pt}{\isacharparenright}{\kern0pt}{\isachardoublequoteclose}}%
\SNIP{definition:dotBrakeCaliper-------------------at-pre-0}{%
\setisabellecontext{Brake{\isacharunderscore}{\kern0pt}System}%
\isakeywordONE{definition}\isamarkupfalse%
\ dot\isactrlsub B\isactrlsub r\isactrlsub a\isactrlsub k\isactrlsub e\isactrlsub C\isactrlsub a\isactrlsub l\isactrlsub i\isactrlsub p\isactrlsub e\isactrlsub r{\isasymP}{\isasymI}{\isasymS}{\isasymT}{\isasymO}{\isasymN}{\isasymD}{\isasymI}{\isasymA}{\isasymM}{\isasymE}{\isasymT}{\isasymE}{\isasymR}{\isasymI}{\isasymN}{\isasymM}{\isasymM}{\isacharunderscore}{\kern0pt}at{\isacharunderscore}{\kern0pt}pre\ {\isacharcolon}{\kern0pt}{\isacharcolon}{\kern0pt}\isanewline}%
\SNIP{definition:dotBrakeCaliper-------------------at-pre-1}{%
\ \ {\isachardoublequoteopen}BrakeCaliper\ {\isasymRightarrow}\ Integer{\isachardoublequoteclose}\isanewline}%
\SNIP{definition:dotBrakeCaliper-------------------at-pre-2}{%
\ \ \ \ \ \ \ \ \ \ \ \ \ \ {\isacharparenleft}{\kern0pt}{\isachardoublequoteopen}{\isacharparenleft}{\kern0pt}{\isadigit{1}}{\isacharparenleft}{\kern0pt}{\isacharunderscore}{\kern0pt}{\isacharparenright}{\kern0pt}{\isachardot}{\kern0pt}pistonDiameterInMM\isactrlsub B\isactrlsub r\isactrlsub a\isactrlsub k\isactrlsub e\isactrlsub C\isactrlsub a\isactrlsub l\isactrlsub i\isactrlsub p\isactrlsub e\isactrlsub r{\isacharat}{\kern0pt}pre{\isacharparenright}{\kern0pt}{\isachardoublequoteclose}\ {\isadigit{5}}{\isadigit{0}}{\isacharparenright}{\kern0pt}\ \isakeywordTWO{where}\isanewline}%
\SNIP{definition:dotBrakeCaliper-------------------at-pre-3}{%
\ \ {\isachardoublequoteopen}{\isacharparenleft}{\kern0pt}X{\isacharparenright}{\kern0pt}{\isachardot}{\kern0pt}pistonDiameterInMM\isactrlsub B\isactrlsub r\isactrlsub a\isactrlsub k\isactrlsub e\isactrlsub C\isactrlsub a\isactrlsub l\isactrlsub i\isactrlsub p\isactrlsub e\isactrlsub r{\isacharat}{\kern0pt}pre\ {\isasymequiv}\ eval{\isacharunderscore}{\kern0pt}extract\ X\isanewline}%
\SNIP{definition:dotBrakeCaliper-------------------at-pre-4}{%
\ \ \ \ \ \ \ \ \ \ \ \ \ \ \ \ \ \ \ \ \ \ \ \ {\isacharparenleft}{\kern0pt}deref{\isacharunderscore}{\kern0pt}oid\isactrlsub B\isactrlsub r\isactrlsub a\isactrlsub k\isactrlsub e\isactrlsub C\isactrlsub a\isactrlsub l\isactrlsub i\isactrlsub p\isactrlsub e\isactrlsub r\ pre\isactrlsub s\isactrlsub t\isactrlsub a\isactrlsub t\isactrlsub e\isanewline}%
\SNIP{definition:dotBrakeCaliper-------------------at-pre-5}{%
\ \ \ \ \ \ \ \ \ \ \ \ \ \ \ \ \ \ \ \ \ \ \ \ \ \ {\isacharparenleft}{\kern0pt}select\isactrlsub B\isactrlsub r\isactrlsub a\isactrlsub k\isactrlsub e\isactrlsub C\isactrlsub a\isactrlsub l\isactrlsub i\isactrlsub p\isactrlsub e\isactrlsub r{\isasymP}{\isasymI}{\isasymS}{\isasymT}{\isasymO}{\isasymN}{\isasymD}{\isasymI}{\isasymA}{\isasymM}{\isasymE}{\isasymT}{\isasymE}{\isasymR}{\isasymI}{\isasymN}{\isasymM}{\isasymM}\isanewline}%
\SNIP{definition:dotBrakeCaliper-------------------at-pre-6}{%
\ \ \ \ \ \ \ \ \ \ \ \ \ \ \ \ \ \ \ \ \ \ \ \ \ \ \ \ reconst\isactrlsub {\isasymT}\isactrlsub {\isacharunderscore}{\kern0pt}\isactrlsub b\isactrlsub a\isactrlsub s\isactrlsub e{\isacharparenright}{\kern0pt}{\isacharparenright}{\kern0pt}{\isachardoublequoteclose}}%
\SNIP{definition:dotBrakeCaliper-----------------------at-pre-0}{%
\setisabellecontext{Brake{\isacharunderscore}{\kern0pt}System}%
\isakeywordONE{definition}\isamarkupfalse%
\ dot\isactrlsub B\isactrlsub r\isactrlsub a\isactrlsub k\isactrlsub e\isactrlsub C\isactrlsub a\isactrlsub l\isactrlsub i\isactrlsub p\isactrlsub e\isactrlsub r{\isasymB}{\isasymR}{\isasymA}{\isasymK}{\isasymE}{\isasymD}{\isasymI}{\isasymS}{\isasymK}{\isasymT}{\isasymH}{\isasymI}{\isasymC}{\isasymK}{\isasymN}{\isasymE}{\isasymS}{\isasymS}{\isasymI}{\isasymN}{\isasymM}{\isasymM}{\isacharunderscore}{\kern0pt}at{\isacharunderscore}{\kern0pt}pre\ {\isacharcolon}{\kern0pt}{\isacharcolon}{\kern0pt}\isanewline}%
\SNIP{definition:dotBrakeCaliper-----------------------at-pre-1}{%
\ \ {\isachardoublequoteopen}BrakeCaliper\ {\isasymRightarrow}\ Integer{\isachardoublequoteclose}\isanewline}%
\SNIP{definition:dotBrakeCaliper-----------------------at-pre-2}{%
\ \ \ \ \ \ \ \ \ \ \ \ \ \ {\isacharparenleft}{\kern0pt}{\isachardoublequoteopen}{\isacharparenleft}{\kern0pt}{\isadigit{1}}{\isacharparenleft}{\kern0pt}{\isacharunderscore}{\kern0pt}{\isacharparenright}{\kern0pt}{\isachardot}{\kern0pt}brakeDiskThicknessInMM\isactrlsub B\isactrlsub r\isactrlsub a\isactrlsub k\isactrlsub e\isactrlsub C\isactrlsub a\isactrlsub l\isactrlsub i\isactrlsub p\isactrlsub e\isactrlsub r{\isacharat}{\kern0pt}pre{\isacharparenright}{\kern0pt}{\isachardoublequoteclose}\ {\isadigit{5}}{\isadigit{0}}{\isacharparenright}{\kern0pt}\ \isakeywordTWO{where}\isanewline}%
\SNIP{definition:dotBrakeCaliper-----------------------at-pre-3}{%
\ \ {\isachardoublequoteopen}{\isacharparenleft}{\kern0pt}X{\isacharparenright}{\kern0pt}{\isachardot}{\kern0pt}brakeDiskThicknessInMM\isactrlsub B\isactrlsub r\isactrlsub a\isactrlsub k\isactrlsub e\isactrlsub C\isactrlsub a\isactrlsub l\isactrlsub i\isactrlsub p\isactrlsub e\isactrlsub r{\isacharat}{\kern0pt}pre\ {\isasymequiv}\ eval{\isacharunderscore}{\kern0pt}extract\ X\isanewline}%
\SNIP{definition:dotBrakeCaliper-----------------------at-pre-4}{%
\ \ \ \ \ \ \ \ \ \ \ \ \ \ \ \ \ \ \ \ \ \ \ \ {\isacharparenleft}{\kern0pt}deref{\isacharunderscore}{\kern0pt}oid\isactrlsub B\isactrlsub r\isactrlsub a\isactrlsub k\isactrlsub e\isactrlsub C\isactrlsub a\isactrlsub l\isactrlsub i\isactrlsub p\isactrlsub e\isactrlsub r\ pre\isactrlsub s\isactrlsub t\isactrlsub a\isactrlsub t\isactrlsub e\isanewline}%
\SNIP{definition:dotBrakeCaliper-----------------------at-pre-5}{%
\ \ \ \ \ \ \ \ \ \ \ \ \ \ \ \ \ \ \ \ \ \ \ \ \ \ {\isacharparenleft}{\kern0pt}select\isactrlsub B\isactrlsub r\isactrlsub a\isactrlsub k\isactrlsub e\isactrlsub C\isactrlsub a\isactrlsub l\isactrlsub i\isactrlsub p\isactrlsub e\isactrlsub r{\isasymB}{\isasymR}{\isasymA}{\isasymK}{\isasymE}{\isasymD}{\isasymI}{\isasymS}{\isasymK}{\isasymT}{\isasymH}{\isasymI}{\isasymC}{\isasymK}{\isasymN}{\isasymE}{\isasymS}{\isasymS}{\isasymI}{\isasymN}{\isasymM}{\isasymM}\isanewline}%
\SNIP{definition:dotBrakeCaliper-----------------------at-pre-6}{%
\ \ \ \ \ \ \ \ \ \ \ \ \ \ \ \ \ \ \ \ \ \ \ \ \ \ \ \ reconst\isactrlsub {\isasymT}\isactrlsub {\isacharunderscore}{\kern0pt}\isactrlsub b\isactrlsub a\isactrlsub s\isactrlsub e{\isacharparenright}{\kern0pt}{\isacharparenright}{\kern0pt}{\isachardoublequoteclose}}%
\SNIP{definition:dotParameter---0}{%
\setisabellecontext{Brake{\isacharunderscore}{\kern0pt}System}%
\isakeywordONE{definition}\isamarkupfalse%
\ dot\isactrlsub P\isactrlsub a\isactrlsub r\isactrlsub a\isactrlsub m\isactrlsub e\isactrlsub t\isactrlsub e\isactrlsub r{\isasymI}{\isasymD}\ {\isacharcolon}{\kern0pt}{\isacharcolon}{\kern0pt}\ {\isachardoublequoteopen}Parameter\ {\isasymRightarrow}\ String{\isachardoublequoteclose}\isanewline}%
\SNIP{definition:dotParameter---1}{%
\ \ \ \ \ \ \ \ \ \ \ \ \ \ {\isacharparenleft}{\kern0pt}{\isachardoublequoteopen}{\isacharparenleft}{\kern0pt}{\isadigit{1}}{\isacharparenleft}{\kern0pt}{\isacharunderscore}{\kern0pt}{\isacharparenright}{\kern0pt}{\isachardot}{\kern0pt}id\isactrlsub P\isactrlsub a\isactrlsub r\isactrlsub a\isactrlsub m\isactrlsub e\isactrlsub t\isactrlsub e\isactrlsub r{\isacharparenright}{\kern0pt}{\isachardoublequoteclose}\ {\isadigit{5}}{\isadigit{0}}{\isacharparenright}{\kern0pt}\ \isakeywordTWO{where}\isanewline}%
\SNIP{definition:dotParameter---2}{%
\ \ {\isachardoublequoteopen}{\isacharparenleft}{\kern0pt}X{\isacharparenright}{\kern0pt}{\isachardot}{\kern0pt}id\isactrlsub P\isactrlsub a\isactrlsub r\isactrlsub a\isactrlsub m\isactrlsub e\isactrlsub t\isactrlsub e\isactrlsub r\ {\isasymequiv}\ eval{\isacharunderscore}{\kern0pt}extract\ X\isanewline}%
\SNIP{definition:dotParameter---3}{%
\ \ \ \ \ \ \ \ \ \ \ \ \ \ \ \ \ \ \ \ \ \ \ \ {\isacharparenleft}{\kern0pt}deref{\isacharunderscore}{\kern0pt}oid\isactrlsub P\isactrlsub a\isactrlsub r\isactrlsub a\isactrlsub m\isactrlsub e\isactrlsub t\isactrlsub e\isactrlsub r\ post\isactrlsub s\isactrlsub t\isactrlsub a\isactrlsub t\isactrlsub e\isanewline}%
\SNIP{definition:dotParameter---4}{%
\ \ \ \ \ \ \ \ \ \ \ \ \ \ \ \ \ \ \ \ \ \ \ \ \ \ {\isacharparenleft}{\kern0pt}select\isactrlsub P\isactrlsub a\isactrlsub r\isactrlsub a\isactrlsub m\isactrlsub e\isactrlsub t\isactrlsub e\isactrlsub r{\isasymI}{\isasymD}\ reconst\isactrlsub {\isasymT}\isactrlsub {\isacharunderscore}{\kern0pt}\isactrlsub b\isactrlsub a\isactrlsub s\isactrlsub e{\isacharparenright}{\kern0pt}{\isacharparenright}{\kern0pt}{\isachardoublequoteclose}}%
\SNIP{definition:dotParameter-----0}{%
\setisabellecontext{Brake{\isacharunderscore}{\kern0pt}System}%
\isakeywordONE{definition}\isamarkupfalse%
\ dot\isactrlsub P\isactrlsub a\isactrlsub r\isactrlsub a\isactrlsub m\isactrlsub e\isactrlsub t\isactrlsub e\isactrlsub r{\isasymN}{\isasymA}{\isasymM}{\isasymE}\ {\isacharcolon}{\kern0pt}{\isacharcolon}{\kern0pt}\ {\isachardoublequoteopen}Parameter\ {\isasymRightarrow}\ String{\isachardoublequoteclose}\isanewline}%
\SNIP{definition:dotParameter-----1}{%
\ \ \ \ \ \ \ \ \ \ \ \ \ \ {\isacharparenleft}{\kern0pt}{\isachardoublequoteopen}{\isacharparenleft}{\kern0pt}{\isadigit{1}}{\isacharparenleft}{\kern0pt}{\isacharunderscore}{\kern0pt}{\isacharparenright}{\kern0pt}{\isachardot}{\kern0pt}name\isactrlsub P\isactrlsub a\isactrlsub r\isactrlsub a\isactrlsub m\isactrlsub e\isactrlsub t\isactrlsub e\isactrlsub r{\isacharparenright}{\kern0pt}{\isachardoublequoteclose}\ {\isadigit{5}}{\isadigit{0}}{\isacharparenright}{\kern0pt}\ \isakeywordTWO{where}\isanewline}%
\SNIP{definition:dotParameter-----2}{%
\ \ {\isachardoublequoteopen}{\isacharparenleft}{\kern0pt}X{\isacharparenright}{\kern0pt}{\isachardot}{\kern0pt}name\isactrlsub P\isactrlsub a\isactrlsub r\isactrlsub a\isactrlsub m\isactrlsub e\isactrlsub t\isactrlsub e\isactrlsub r\ {\isasymequiv}\ eval{\isacharunderscore}{\kern0pt}extract\ X\isanewline}%
\SNIP{definition:dotParameter-----3}{%
\ \ \ \ \ \ \ \ \ \ \ \ \ \ \ \ \ \ \ \ \ \ \ \ {\isacharparenleft}{\kern0pt}deref{\isacharunderscore}{\kern0pt}oid\isactrlsub P\isactrlsub a\isactrlsub r\isactrlsub a\isactrlsub m\isactrlsub e\isactrlsub t\isactrlsub e\isactrlsub r\ post\isactrlsub s\isactrlsub t\isactrlsub a\isactrlsub t\isactrlsub e\isanewline}%
\SNIP{definition:dotParameter-----4}{%
\ \ \ \ \ \ \ \ \ \ \ \ \ \ \ \ \ \ \ \ \ \ \ \ \ \ {\isacharparenleft}{\kern0pt}select\isactrlsub P\isactrlsub a\isactrlsub r\isactrlsub a\isactrlsub m\isactrlsub e\isactrlsub t\isactrlsub e\isactrlsub r{\isasymN}{\isasymA}{\isasymM}{\isasymE}\ reconst\isactrlsub {\isasymT}\isactrlsub {\isacharunderscore}{\kern0pt}\isactrlsub b\isactrlsub a\isactrlsub s\isactrlsub e{\isacharparenright}{\kern0pt}{\isacharparenright}{\kern0pt}{\isachardoublequoteclose}}%
\SNIP{definition:dotParameter------------0}{%
\setisabellecontext{Brake{\isacharunderscore}{\kern0pt}System}%
\isakeywordONE{definition}\isamarkupfalse%
\ dot\isactrlsub P\isactrlsub a\isactrlsub r\isactrlsub a\isactrlsub m\isactrlsub e\isactrlsub t\isactrlsub e\isactrlsub r{\isasymD}{\isasymE}{\isasymS}{\isasymC}{\isasymR}{\isasymI}{\isasymP}{\isasymT}{\isasymI}{\isasymO}{\isasymN}\ {\isacharcolon}{\kern0pt}{\isacharcolon}{\kern0pt}\ {\isachardoublequoteopen}Parameter\ {\isasymRightarrow}\ String{\isachardoublequoteclose}\isanewline}%
\SNIP{definition:dotParameter------------1}{%
\ \ \ \ \ \ \ \ \ \ \ \ \ \ {\isacharparenleft}{\kern0pt}{\isachardoublequoteopen}{\isacharparenleft}{\kern0pt}{\isadigit{1}}{\isacharparenleft}{\kern0pt}{\isacharunderscore}{\kern0pt}{\isacharparenright}{\kern0pt}{\isachardot}{\kern0pt}description\isactrlsub P\isactrlsub a\isactrlsub r\isactrlsub a\isactrlsub m\isactrlsub e\isactrlsub t\isactrlsub e\isactrlsub r{\isacharparenright}{\kern0pt}{\isachardoublequoteclose}\ {\isadigit{5}}{\isadigit{0}}{\isacharparenright}{\kern0pt}\ \isakeywordTWO{where}\isanewline}%
\SNIP{definition:dotParameter------------2}{%
\ \ {\isachardoublequoteopen}{\isacharparenleft}{\kern0pt}X{\isacharparenright}{\kern0pt}{\isachardot}{\kern0pt}description\isactrlsub P\isactrlsub a\isactrlsub r\isactrlsub a\isactrlsub m\isactrlsub e\isactrlsub t\isactrlsub e\isactrlsub r\ {\isasymequiv}\ eval{\isacharunderscore}{\kern0pt}extract\ X\isanewline}%
\SNIP{definition:dotParameter------------3}{%
\ \ \ \ \ \ \ \ \ \ \ \ \ \ \ \ \ \ \ \ \ \ \ \ {\isacharparenleft}{\kern0pt}deref{\isacharunderscore}{\kern0pt}oid\isactrlsub P\isactrlsub a\isactrlsub r\isactrlsub a\isactrlsub m\isactrlsub e\isactrlsub t\isactrlsub e\isactrlsub r\ post\isactrlsub s\isactrlsub t\isactrlsub a\isactrlsub t\isactrlsub e\isanewline}%
\SNIP{definition:dotParameter------------4}{%
\ \ \ \ \ \ \ \ \ \ \ \ \ \ \ \ \ \ \ \ \ \ \ \ \ \ {\isacharparenleft}{\kern0pt}select\isactrlsub P\isactrlsub a\isactrlsub r\isactrlsub a\isactrlsub m\isactrlsub e\isactrlsub t\isactrlsub e\isactrlsub r{\isasymD}{\isasymE}{\isasymS}{\isasymC}{\isasymR}{\isasymI}{\isasymP}{\isasymT}{\isasymI}{\isasymO}{\isasymN}\ reconst\isactrlsub {\isasymT}\isactrlsub {\isacharunderscore}{\kern0pt}\isactrlsub b\isactrlsub a\isactrlsub s\isactrlsub e{\isacharparenright}{\kern0pt}{\isacharparenright}{\kern0pt}{\isachardoublequoteclose}}%
\SNIP{definition:dotParameter---at-pre-0}{%
\setisabellecontext{Brake{\isacharunderscore}{\kern0pt}System}%
\isakeywordONE{definition}\isamarkupfalse%
\ dot\isactrlsub P\isactrlsub a\isactrlsub r\isactrlsub a\isactrlsub m\isactrlsub e\isactrlsub t\isactrlsub e\isactrlsub r{\isasymI}{\isasymD}{\isacharunderscore}{\kern0pt}at{\isacharunderscore}{\kern0pt}pre\ {\isacharcolon}{\kern0pt}{\isacharcolon}{\kern0pt}\ {\isachardoublequoteopen}Parameter\ {\isasymRightarrow}\ String{\isachardoublequoteclose}\isanewline}%
\SNIP{definition:dotParameter---at-pre-1}{%
\ \ \ \ \ \ \ \ \ \ \ \ \ \ {\isacharparenleft}{\kern0pt}{\isachardoublequoteopen}{\isacharparenleft}{\kern0pt}{\isadigit{1}}{\isacharparenleft}{\kern0pt}{\isacharunderscore}{\kern0pt}{\isacharparenright}{\kern0pt}{\isachardot}{\kern0pt}id\isactrlsub P\isactrlsub a\isactrlsub r\isactrlsub a\isactrlsub m\isactrlsub e\isactrlsub t\isactrlsub e\isactrlsub r{\isacharat}{\kern0pt}pre{\isacharparenright}{\kern0pt}{\isachardoublequoteclose}\ {\isadigit{5}}{\isadigit{0}}{\isacharparenright}{\kern0pt}\ \isakeywordTWO{where}\isanewline}%
\SNIP{definition:dotParameter---at-pre-2}{%
\ \ {\isachardoublequoteopen}{\isacharparenleft}{\kern0pt}X{\isacharparenright}{\kern0pt}{\isachardot}{\kern0pt}id\isactrlsub P\isactrlsub a\isactrlsub r\isactrlsub a\isactrlsub m\isactrlsub e\isactrlsub t\isactrlsub e\isactrlsub r{\isacharat}{\kern0pt}pre\ {\isasymequiv}\ eval{\isacharunderscore}{\kern0pt}extract\ X\isanewline}%
\SNIP{definition:dotParameter---at-pre-3}{%
\ \ \ \ \ \ \ \ \ \ \ \ \ \ \ \ \ \ \ \ \ \ \ \ {\isacharparenleft}{\kern0pt}deref{\isacharunderscore}{\kern0pt}oid\isactrlsub P\isactrlsub a\isactrlsub r\isactrlsub a\isactrlsub m\isactrlsub e\isactrlsub t\isactrlsub e\isactrlsub r\ pre\isactrlsub s\isactrlsub t\isactrlsub a\isactrlsub t\isactrlsub e\isanewline}%
\SNIP{definition:dotParameter---at-pre-4}{%
\ \ \ \ \ \ \ \ \ \ \ \ \ \ \ \ \ \ \ \ \ \ \ \ \ \ {\isacharparenleft}{\kern0pt}select\isactrlsub P\isactrlsub a\isactrlsub r\isactrlsub a\isactrlsub m\isactrlsub e\isactrlsub t\isactrlsub e\isactrlsub r{\isasymI}{\isasymD}\ reconst\isactrlsub {\isasymT}\isactrlsub {\isacharunderscore}{\kern0pt}\isactrlsub b\isactrlsub a\isactrlsub s\isactrlsub e{\isacharparenright}{\kern0pt}{\isacharparenright}{\kern0pt}{\isachardoublequoteclose}}%
\SNIP{definition:dotParameter-----at-pre-0}{%
\setisabellecontext{Brake{\isacharunderscore}{\kern0pt}System}%
\isakeywordONE{definition}\isamarkupfalse%
\ dot\isactrlsub P\isactrlsub a\isactrlsub r\isactrlsub a\isactrlsub m\isactrlsub e\isactrlsub t\isactrlsub e\isactrlsub r{\isasymN}{\isasymA}{\isasymM}{\isasymE}{\isacharunderscore}{\kern0pt}at{\isacharunderscore}{\kern0pt}pre\ {\isacharcolon}{\kern0pt}{\isacharcolon}{\kern0pt}\ {\isachardoublequoteopen}Parameter\ {\isasymRightarrow}\ String{\isachardoublequoteclose}\isanewline}%
\SNIP{definition:dotParameter-----at-pre-1}{%
\ \ \ \ \ \ \ \ \ \ \ \ \ \ {\isacharparenleft}{\kern0pt}{\isachardoublequoteopen}{\isacharparenleft}{\kern0pt}{\isadigit{1}}{\isacharparenleft}{\kern0pt}{\isacharunderscore}{\kern0pt}{\isacharparenright}{\kern0pt}{\isachardot}{\kern0pt}name\isactrlsub P\isactrlsub a\isactrlsub r\isactrlsub a\isactrlsub m\isactrlsub e\isactrlsub t\isactrlsub e\isactrlsub r{\isacharat}{\kern0pt}pre{\isacharparenright}{\kern0pt}{\isachardoublequoteclose}\ {\isadigit{5}}{\isadigit{0}}{\isacharparenright}{\kern0pt}\ \isakeywordTWO{where}\isanewline}%
\SNIP{definition:dotParameter-----at-pre-2}{%
\ \ {\isachardoublequoteopen}{\isacharparenleft}{\kern0pt}X{\isacharparenright}{\kern0pt}{\isachardot}{\kern0pt}name\isactrlsub P\isactrlsub a\isactrlsub r\isactrlsub a\isactrlsub m\isactrlsub e\isactrlsub t\isactrlsub e\isactrlsub r{\isacharat}{\kern0pt}pre\ {\isasymequiv}\ eval{\isacharunderscore}{\kern0pt}extract\ X\isanewline}%
\SNIP{definition:dotParameter-----at-pre-3}{%
\ \ \ \ \ \ \ \ \ \ \ \ \ \ \ \ \ \ \ \ \ \ \ \ {\isacharparenleft}{\kern0pt}deref{\isacharunderscore}{\kern0pt}oid\isactrlsub P\isactrlsub a\isactrlsub r\isactrlsub a\isactrlsub m\isactrlsub e\isactrlsub t\isactrlsub e\isactrlsub r\ pre\isactrlsub s\isactrlsub t\isactrlsub a\isactrlsub t\isactrlsub e\isanewline}%
\SNIP{definition:dotParameter-----at-pre-4}{%
\ \ \ \ \ \ \ \ \ \ \ \ \ \ \ \ \ \ \ \ \ \ \ \ \ \ {\isacharparenleft}{\kern0pt}select\isactrlsub P\isactrlsub a\isactrlsub r\isactrlsub a\isactrlsub m\isactrlsub e\isactrlsub t\isactrlsub e\isactrlsub r{\isasymN}{\isasymA}{\isasymM}{\isasymE}\ reconst\isactrlsub {\isasymT}\isactrlsub {\isacharunderscore}{\kern0pt}\isactrlsub b\isactrlsub a\isactrlsub s\isactrlsub e{\isacharparenright}{\kern0pt}{\isacharparenright}{\kern0pt}{\isachardoublequoteclose}}%
\SNIP{definition:dotParameter------------at-pre-0}{%
\setisabellecontext{Brake{\isacharunderscore}{\kern0pt}System}%
\isakeywordONE{definition}\isamarkupfalse%
\ dot\isactrlsub P\isactrlsub a\isactrlsub r\isactrlsub a\isactrlsub m\isactrlsub e\isactrlsub t\isactrlsub e\isactrlsub r{\isasymD}{\isasymE}{\isasymS}{\isasymC}{\isasymR}{\isasymI}{\isasymP}{\isasymT}{\isasymI}{\isasymO}{\isasymN}{\isacharunderscore}{\kern0pt}at{\isacharunderscore}{\kern0pt}pre\ {\isacharcolon}{\kern0pt}{\isacharcolon}{\kern0pt}\ {\isachardoublequoteopen}Parameter\ {\isasymRightarrow}\ String{\isachardoublequoteclose}\isanewline}%
\SNIP{definition:dotParameter------------at-pre-1}{%
\ \ \ \ \ \ \ \ \ \ \ \ \ \ {\isacharparenleft}{\kern0pt}{\isachardoublequoteopen}{\isacharparenleft}{\kern0pt}{\isadigit{1}}{\isacharparenleft}{\kern0pt}{\isacharunderscore}{\kern0pt}{\isacharparenright}{\kern0pt}{\isachardot}{\kern0pt}description\isactrlsub P\isactrlsub a\isactrlsub r\isactrlsub a\isactrlsub m\isactrlsub e\isactrlsub t\isactrlsub e\isactrlsub r{\isacharat}{\kern0pt}pre{\isacharparenright}{\kern0pt}{\isachardoublequoteclose}\ {\isadigit{5}}{\isadigit{0}}{\isacharparenright}{\kern0pt}\ \isakeywordTWO{where}\isanewline}%
\SNIP{definition:dotParameter------------at-pre-2}{%
\ \ {\isachardoublequoteopen}{\isacharparenleft}{\kern0pt}X{\isacharparenright}{\kern0pt}{\isachardot}{\kern0pt}description\isactrlsub P\isactrlsub a\isactrlsub r\isactrlsub a\isactrlsub m\isactrlsub e\isactrlsub t\isactrlsub e\isactrlsub r{\isacharat}{\kern0pt}pre\ {\isasymequiv}\ eval{\isacharunderscore}{\kern0pt}extract\ X\isanewline}%
\SNIP{definition:dotParameter------------at-pre-3}{%
\ \ \ \ \ \ \ \ \ \ \ \ \ \ \ \ \ \ \ \ \ \ \ \ {\isacharparenleft}{\kern0pt}deref{\isacharunderscore}{\kern0pt}oid\isactrlsub P\isactrlsub a\isactrlsub r\isactrlsub a\isactrlsub m\isactrlsub e\isactrlsub t\isactrlsub e\isactrlsub r\ pre\isactrlsub s\isactrlsub t\isactrlsub a\isactrlsub t\isactrlsub e\isanewline}%
\SNIP{definition:dotParameter------------at-pre-4}{%
\ \ \ \ \ \ \ \ \ \ \ \ \ \ \ \ \ \ \ \ \ \ \ \ \ \ {\isacharparenleft}{\kern0pt}select\isactrlsub P\isactrlsub a\isactrlsub r\isactrlsub a\isactrlsub m\isactrlsub e\isactrlsub t\isactrlsub e\isactrlsub r{\isasymD}{\isasymE}{\isasymS}{\isasymC}{\isasymR}{\isasymI}{\isasymP}{\isasymT}{\isasymI}{\isasymO}{\isasymN}\ reconst\isactrlsub {\isasymT}\isactrlsub {\isacharunderscore}{\kern0pt}\isactrlsub b\isactrlsub a\isactrlsub s\isactrlsub e{\isacharparenright}{\kern0pt}{\isacharparenright}{\kern0pt}{\isachardoublequoteclose}}%
\SNIP{definition:dotNamespace---0}{%
\setisabellecontext{Brake{\isacharunderscore}{\kern0pt}System}%
\isakeywordONE{definition}\isamarkupfalse%
\ dot\isactrlsub N\isactrlsub a\isactrlsub m\isactrlsub e\isactrlsub s\isactrlsub p\isactrlsub a\isactrlsub c\isactrlsub e{\isasymI}{\isasymD}\ {\isacharcolon}{\kern0pt}{\isacharcolon}{\kern0pt}\ {\isachardoublequoteopen}Namespace\ {\isasymRightarrow}\ String{\isachardoublequoteclose}\isanewline}%
\SNIP{definition:dotNamespace---1}{%
\ \ \ \ \ \ \ \ \ \ \ \ \ \ {\isacharparenleft}{\kern0pt}{\isachardoublequoteopen}{\isacharparenleft}{\kern0pt}{\isadigit{1}}{\isacharparenleft}{\kern0pt}{\isacharunderscore}{\kern0pt}{\isacharparenright}{\kern0pt}{\isachardot}{\kern0pt}id\isactrlsub N\isactrlsub a\isactrlsub m\isactrlsub e\isactrlsub s\isactrlsub p\isactrlsub a\isactrlsub c\isactrlsub e{\isacharparenright}{\kern0pt}{\isachardoublequoteclose}\ {\isadigit{5}}{\isadigit{0}}{\isacharparenright}{\kern0pt}\ \isakeywordTWO{where}\isanewline}%
\SNIP{definition:dotNamespace---2}{%
\ \ {\isachardoublequoteopen}{\isacharparenleft}{\kern0pt}X{\isacharparenright}{\kern0pt}{\isachardot}{\kern0pt}id\isactrlsub N\isactrlsub a\isactrlsub m\isactrlsub e\isactrlsub s\isactrlsub p\isactrlsub a\isactrlsub c\isactrlsub e\ {\isasymequiv}\ eval{\isacharunderscore}{\kern0pt}extract\ X\isanewline}%
\SNIP{definition:dotNamespace---3}{%
\ \ \ \ \ \ \ \ \ \ \ \ \ \ \ \ \ \ \ \ \ \ \ \ {\isacharparenleft}{\kern0pt}deref{\isacharunderscore}{\kern0pt}oid\isactrlsub N\isactrlsub a\isactrlsub m\isactrlsub e\isactrlsub s\isactrlsub p\isactrlsub a\isactrlsub c\isactrlsub e\ post\isactrlsub s\isactrlsub t\isactrlsub a\isactrlsub t\isactrlsub e\isanewline}%
\SNIP{definition:dotNamespace---4}{%
\ \ \ \ \ \ \ \ \ \ \ \ \ \ \ \ \ \ \ \ \ \ \ \ \ \ {\isacharparenleft}{\kern0pt}select\isactrlsub N\isactrlsub a\isactrlsub m\isactrlsub e\isactrlsub s\isactrlsub p\isactrlsub a\isactrlsub c\isactrlsub e{\isasymI}{\isasymD}\ reconst\isactrlsub {\isasymT}\isactrlsub {\isacharunderscore}{\kern0pt}\isactrlsub b\isactrlsub a\isactrlsub s\isactrlsub e{\isacharparenright}{\kern0pt}{\isacharparenright}{\kern0pt}{\isachardoublequoteclose}}%
\SNIP{definition:dotNamespace-----0}{%
\setisabellecontext{Brake{\isacharunderscore}{\kern0pt}System}%
\isakeywordONE{definition}\isamarkupfalse%
\ dot\isactrlsub N\isactrlsub a\isactrlsub m\isactrlsub e\isactrlsub s\isactrlsub p\isactrlsub a\isactrlsub c\isactrlsub e{\isasymN}{\isasymA}{\isasymM}{\isasymE}\ {\isacharcolon}{\kern0pt}{\isacharcolon}{\kern0pt}\ {\isachardoublequoteopen}Namespace\ {\isasymRightarrow}\ String{\isachardoublequoteclose}\isanewline}%
\SNIP{definition:dotNamespace-----1}{%
\ \ \ \ \ \ \ \ \ \ \ \ \ \ {\isacharparenleft}{\kern0pt}{\isachardoublequoteopen}{\isacharparenleft}{\kern0pt}{\isadigit{1}}{\isacharparenleft}{\kern0pt}{\isacharunderscore}{\kern0pt}{\isacharparenright}{\kern0pt}{\isachardot}{\kern0pt}name\isactrlsub N\isactrlsub a\isactrlsub m\isactrlsub e\isactrlsub s\isactrlsub p\isactrlsub a\isactrlsub c\isactrlsub e{\isacharparenright}{\kern0pt}{\isachardoublequoteclose}\ {\isadigit{5}}{\isadigit{0}}{\isacharparenright}{\kern0pt}\ \isakeywordTWO{where}\isanewline}%
\SNIP{definition:dotNamespace-----2}{%
\ \ {\isachardoublequoteopen}{\isacharparenleft}{\kern0pt}X{\isacharparenright}{\kern0pt}{\isachardot}{\kern0pt}name\isactrlsub N\isactrlsub a\isactrlsub m\isactrlsub e\isactrlsub s\isactrlsub p\isactrlsub a\isactrlsub c\isactrlsub e\ {\isasymequiv}\ eval{\isacharunderscore}{\kern0pt}extract\ X\isanewline}%
\SNIP{definition:dotNamespace-----3}{%
\ \ \ \ \ \ \ \ \ \ \ \ \ \ \ \ \ \ \ \ \ \ \ \ {\isacharparenleft}{\kern0pt}deref{\isacharunderscore}{\kern0pt}oid\isactrlsub N\isactrlsub a\isactrlsub m\isactrlsub e\isactrlsub s\isactrlsub p\isactrlsub a\isactrlsub c\isactrlsub e\ post\isactrlsub s\isactrlsub t\isactrlsub a\isactrlsub t\isactrlsub e\isanewline}%
\SNIP{definition:dotNamespace-----4}{%
\ \ \ \ \ \ \ \ \ \ \ \ \ \ \ \ \ \ \ \ \ \ \ \ \ \ {\isacharparenleft}{\kern0pt}select\isactrlsub N\isactrlsub a\isactrlsub m\isactrlsub e\isactrlsub s\isactrlsub p\isactrlsub a\isactrlsub c\isactrlsub e{\isasymN}{\isasymA}{\isasymM}{\isasymE}\ reconst\isactrlsub {\isasymT}\isactrlsub {\isacharunderscore}{\kern0pt}\isactrlsub b\isactrlsub a\isactrlsub s\isactrlsub e{\isacharparenright}{\kern0pt}{\isacharparenright}{\kern0pt}{\isachardoublequoteclose}}%
\SNIP{definition:dotNamespace------------0}{%
\setisabellecontext{Brake{\isacharunderscore}{\kern0pt}System}%
\isakeywordONE{definition}\isamarkupfalse%
\ dot\isactrlsub N\isactrlsub a\isactrlsub m\isactrlsub e\isactrlsub s\isactrlsub p\isactrlsub a\isactrlsub c\isactrlsub e{\isasymD}{\isasymE}{\isasymS}{\isasymC}{\isasymR}{\isasymI}{\isasymP}{\isasymT}{\isasymI}{\isasymO}{\isasymN}\ {\isacharcolon}{\kern0pt}{\isacharcolon}{\kern0pt}\ {\isachardoublequoteopen}Namespace\ {\isasymRightarrow}\ String{\isachardoublequoteclose}\isanewline}%
\SNIP{definition:dotNamespace------------1}{%
\ \ \ \ \ \ \ \ \ \ \ \ \ \ {\isacharparenleft}{\kern0pt}{\isachardoublequoteopen}{\isacharparenleft}{\kern0pt}{\isadigit{1}}{\isacharparenleft}{\kern0pt}{\isacharunderscore}{\kern0pt}{\isacharparenright}{\kern0pt}{\isachardot}{\kern0pt}description\isactrlsub N\isactrlsub a\isactrlsub m\isactrlsub e\isactrlsub s\isactrlsub p\isactrlsub a\isactrlsub c\isactrlsub e{\isacharparenright}{\kern0pt}{\isachardoublequoteclose}\ {\isadigit{5}}{\isadigit{0}}{\isacharparenright}{\kern0pt}\ \isakeywordTWO{where}\isanewline}%
\SNIP{definition:dotNamespace------------2}{%
\ \ {\isachardoublequoteopen}{\isacharparenleft}{\kern0pt}X{\isacharparenright}{\kern0pt}{\isachardot}{\kern0pt}description\isactrlsub N\isactrlsub a\isactrlsub m\isactrlsub e\isactrlsub s\isactrlsub p\isactrlsub a\isactrlsub c\isactrlsub e\ {\isasymequiv}\ eval{\isacharunderscore}{\kern0pt}extract\ X\isanewline}%
\SNIP{definition:dotNamespace------------3}{%
\ \ \ \ \ \ \ \ \ \ \ \ \ \ \ \ \ \ \ \ \ \ \ \ {\isacharparenleft}{\kern0pt}deref{\isacharunderscore}{\kern0pt}oid\isactrlsub N\isactrlsub a\isactrlsub m\isactrlsub e\isactrlsub s\isactrlsub p\isactrlsub a\isactrlsub c\isactrlsub e\ post\isactrlsub s\isactrlsub t\isactrlsub a\isactrlsub t\isactrlsub e\isanewline}%
\SNIP{definition:dotNamespace------------4}{%
\ \ \ \ \ \ \ \ \ \ \ \ \ \ \ \ \ \ \ \ \ \ \ \ \ \ {\isacharparenleft}{\kern0pt}select\isactrlsub N\isactrlsub a\isactrlsub m\isactrlsub e\isactrlsub s\isactrlsub p\isactrlsub a\isactrlsub c\isactrlsub e{\isasymD}{\isasymE}{\isasymS}{\isasymC}{\isasymR}{\isasymI}{\isasymP}{\isasymT}{\isasymI}{\isasymO}{\isasymN}\ reconst\isactrlsub {\isasymT}\isactrlsub {\isacharunderscore}{\kern0pt}\isactrlsub b\isactrlsub a\isactrlsub s\isactrlsub e{\isacharparenright}{\kern0pt}{\isacharparenright}{\kern0pt}{\isachardoublequoteclose}}%
\SNIP{definition:deref-assocs2-----------0}{%
\setisabellecontext{Brake{\isacharunderscore}{\kern0pt}System}%
\isakeywordONE{definition}\isamarkupfalse%
\ deref{\isacharunderscore}{\kern0pt}assocs\isactrlsub {\isadigit{2}}{\isasymP}{\isasymA}{\isasymR}{\isasymA}{\isasymM}{\isasymE}{\isasymT}{\isasymE}{\isasymR}{\isasymS}\ {\isacharcolon}{\kern0pt}{\isacharcolon}{\kern0pt}\ {\isachardoublequoteopen}{\isacharparenleft}{\kern0pt}{\isacharparenleft}{\kern0pt}{\isasymAA}{\isacharcomma}{\kern0pt}\ {\isasymAA}\ state{\isacharparenright}{\kern0pt}\ val{\isacharparenright}{\kern0pt}\ {\isasymRightarrow}\isanewline}%
\SNIP{definition:deref-assocs2-----------1}{%
\ \ \ \ \ \ \ \ \ \ \ \ \ \ \ \ \ \ \ \ \ \ \ \ \ \ \ \ \ \ \ \ \ \ \ \ \ \ \ \ \ \ \ \ {\isacharparenleft}{\kern0pt}oid\ list\ {\isasymRightarrow}\ {\isacharparenleft}{\kern0pt}{\isasymAA}{\isacharcomma}{\kern0pt}\ {\isacharprime}{\kern0pt}a{\isacharcolon}{\kern0pt}{\isacharcolon}{\kern0pt}null{\isacharparenright}{\kern0pt}\ val{\isacharparenright}{\kern0pt}\ {\isasymRightarrow}\isanewline}%
\SNIP{definition:deref-assocs2-----------2}{%
\ \ \ \ \ \ \ \ \ \ \ \ \ \ \ \ \ \ \ \ \ \ \ \ \ \ \ \ \ \ \ \ \ \ \ \ \ \ \ \ \ \ \ \ {\isasymT}\isactrlsub N\isactrlsub a\isactrlsub m\isactrlsub e\isactrlsub s\isactrlsub p\isactrlsub a\isactrlsub c\isactrlsub e\ {\isasymRightarrow}\ {\isacharparenleft}{\kern0pt}{\isasymAA}{\isacharcomma}{\kern0pt}\ {\isacharprime}{\kern0pt}a{\isacharparenright}{\kern0pt}\ val{\isachardoublequoteclose}\ \isakeywordTWO{where}\isanewline}%
\SNIP{definition:deref-assocs2-----------3}{%
\ \ {\isachardoublequoteopen}deref{\isacharunderscore}{\kern0pt}assocs\isactrlsub {\isadigit{2}}{\isasymP}{\isasymA}{\isasymR}{\isasymA}{\isasymM}{\isasymE}{\isasymT}{\isasymE}{\isasymR}{\isasymS}\ fst\isactrlsub s\isactrlsub n\isactrlsub d\ f\ {\isasymequiv}\ {\isacharparenleft}{\kern0pt}{\isasymlambda}\ mk\isactrlsub N\isactrlsub a\isactrlsub m\isactrlsub e\isactrlsub s\isactrlsub p\isactrlsub a\isactrlsub c\isactrlsub e\ {\isacharparenleft}{\kern0pt}oid{\isacharcolon}{\kern0pt}{\isacharcolon}{\kern0pt}oid{\isacharparenright}{\kern0pt}\isanewline}%
\SNIP{definition:deref-assocs2-----------4}{%
\ \ \ \ \ \ \ \ \ \ {\isacharparenleft}{\kern0pt}{\isacharunderscore}{\kern0pt}{\isacharcolon}{\kern0pt}{\isacharcolon}{\kern0pt}{\isasymlangle}string{\isasymrangle}\isactrlsub {\isasymbottom}{\isacharparenright}{\kern0pt}\ {\isacharparenleft}{\kern0pt}{\isacharunderscore}{\kern0pt}{\isacharcolon}{\kern0pt}{\isacharcolon}{\kern0pt}{\isasymlangle}string{\isasymrangle}\isactrlsub {\isasymbottom}{\isacharparenright}{\kern0pt}\ {\isacharparenleft}{\kern0pt}{\isacharunderscore}{\kern0pt}{\isacharcolon}{\kern0pt}{\isacharcolon}{\kern0pt}{\isasymlangle}string{\isasymrangle}\isactrlsub {\isasymbottom}{\isacharparenright}{\kern0pt}\ {\isasymRightarrow}\isanewline}%
\SNIP{definition:deref-assocs2-----------5}{%
\ \ \ \ \ \ deref{\isacharunderscore}{\kern0pt}assocs\ fst\isactrlsub s\isactrlsub n\isactrlsub d\ switch\isactrlsub {\isadigit{2}}{\isacharunderscore}{\kern0pt}{\isadigit{1}}\ oid\isactrlsub N\isactrlsub a\isactrlsub m\isactrlsub e\isactrlsub s\isactrlsub p\isactrlsub a\isactrlsub c\isactrlsub e{\isasymP}{\isasymA}{\isasymR}{\isasymA}{\isasymM}{\isasymE}{\isasymT}{\isasymE}{\isasymR}{\isasymS}\ f\ oid{\isacharparenright}{\kern0pt}{\isachardoublequoteclose}}%
\SNIP{text:772bcc-0}{%
\setisabellecontext{Brake{\isacharunderscore}{\kern0pt}System}%
Accessor for Namespace's association {\isasymP}{\isasymA}{\isasymR}{\isasymA}{\isasymM}{\isasymE}{\isasymT}{\isasymE}{\isasymR}{\isasymS} to Parameter\isamarkuptrue%
}%
\SNIP{definition:dotNamespace-----------0}{%
\setisabellecontext{Brake{\isacharunderscore}{\kern0pt}System}%
\isakeywordONE{definition}\isamarkupfalse%
\ dot\isactrlsub N\isactrlsub a\isactrlsub m\isactrlsub e\isactrlsub s\isactrlsub p\isactrlsub a\isactrlsub c\isactrlsub e{\isasymP}{\isasymA}{\isasymR}{\isasymA}{\isasymM}{\isasymE}{\isasymT}{\isasymE}{\isasymR}{\isasymS}\ {\isacharcolon}{\kern0pt}{\isacharcolon}{\kern0pt}\ {\isachardoublequoteopen}Namespace\ {\isasymRightarrow}\ Set{\isacharunderscore}{\kern0pt}Parameter{\isachardoublequoteclose}\isanewline}%
\SNIP{definition:dotNamespace-----------1}{%
\ \ \ \ \ \ \ \ \ \ \ \ \ \ {\isacharparenleft}{\kern0pt}{\isachardoublequoteopen}{\isacharparenleft}{\kern0pt}{\isadigit{1}}{\isacharparenleft}{\kern0pt}{\isacharunderscore}{\kern0pt}{\isacharparenright}{\kern0pt}{\isachardot}{\kern0pt}parameters{\isacharparenright}{\kern0pt}{\isachardoublequoteclose}\ {\isadigit{5}}{\isadigit{0}}{\isacharparenright}{\kern0pt}\ \isakeywordTWO{where}\isanewline}%
\SNIP{definition:dotNamespace-----------2}{%
\ \ {\isachardoublequoteopen}{\isacharparenleft}{\kern0pt}X{\isacharparenright}{\kern0pt}{\isachardot}{\kern0pt}parameters\ {\isasymequiv}\ eval{\isacharunderscore}{\kern0pt}extract\ X\isanewline}%
\SNIP{definition:dotNamespace-----------3}{%
\ \ \ \ \ \ \ \ \ \ \ \ \ \ \ \ \ \ \ \ {\isacharparenleft}{\kern0pt}deref{\isacharunderscore}{\kern0pt}oid\isactrlsub N\isactrlsub a\isactrlsub m\isactrlsub e\isactrlsub s\isactrlsub p\isactrlsub a\isactrlsub c\isactrlsub e\ post\isactrlsub s\isactrlsub t\isactrlsub a\isactrlsub t\isactrlsub e\isanewline}%
\SNIP{definition:dotNamespace-----------4}{%
\ \ \ \ \ \ \ \ \ \ \ \ \ \ \ \ \ \ \ \ \ \ {\isacharparenleft}{\kern0pt}deref{\isacharunderscore}{\kern0pt}assocs\isactrlsub {\isadigit{2}}{\isasymP}{\isasymA}{\isasymR}{\isasymA}{\isasymM}{\isasymE}{\isasymT}{\isasymE}{\isasymR}{\isasymS}\ post\isactrlsub s\isactrlsub t\isactrlsub a\isactrlsub t\isactrlsub e\isanewline}%
\SNIP{definition:dotNamespace-----------5}{%
\ \ \ \ \ \ \ \ \ \ \ \ \ \ \ \ \ \ \ \ \ \ \ \ {\isacharparenleft}{\kern0pt}select\isactrlsub N\isactrlsub a\isactrlsub m\isactrlsub e\isactrlsub s\isactrlsub p\isactrlsub a\isactrlsub c\isactrlsub e{\isasymP}{\isasymA}{\isasymR}{\isasymA}{\isasymM}{\isasymE}{\isasymT}{\isasymE}{\isasymR}{\isasymS}\isanewline}%
\SNIP{definition:dotNamespace-----------6}{%
\ \ \ \ \ \ \ \ \ \ \ \ \ \ \ \ \ \ \ \ \ \ \ \ \ \ {\isacharparenleft}{\kern0pt}deref{\isacharunderscore}{\kern0pt}oid\isactrlsub P\isactrlsub a\isactrlsub r\isactrlsub a\isactrlsub m\isactrlsub e\isactrlsub t\isactrlsub e\isactrlsub r\ post\isactrlsub s\isactrlsub t\isactrlsub a\isactrlsub t\isactrlsub e{\isacharparenright}{\kern0pt}{\isacharparenright}{\kern0pt}{\isacharparenright}{\kern0pt}{\isacharparenright}{\kern0pt}{\isachardoublequoteclose}}%
\SNIP{definition:dotNamespace---at-pre-0}{%
\setisabellecontext{Brake{\isacharunderscore}{\kern0pt}System}%
\isakeywordONE{definition}\isamarkupfalse%
\ dot\isactrlsub N\isactrlsub a\isactrlsub m\isactrlsub e\isactrlsub s\isactrlsub p\isactrlsub a\isactrlsub c\isactrlsub e{\isasymI}{\isasymD}{\isacharunderscore}{\kern0pt}at{\isacharunderscore}{\kern0pt}pre\ {\isacharcolon}{\kern0pt}{\isacharcolon}{\kern0pt}\ {\isachardoublequoteopen}Namespace\ {\isasymRightarrow}\ String{\isachardoublequoteclose}\isanewline}%
\SNIP{definition:dotNamespace---at-pre-1}{%
\ \ \ \ \ \ \ \ \ \ \ \ \ \ {\isacharparenleft}{\kern0pt}{\isachardoublequoteopen}{\isacharparenleft}{\kern0pt}{\isadigit{1}}{\isacharparenleft}{\kern0pt}{\isacharunderscore}{\kern0pt}{\isacharparenright}{\kern0pt}{\isachardot}{\kern0pt}id\isactrlsub N\isactrlsub a\isactrlsub m\isactrlsub e\isactrlsub s\isactrlsub p\isactrlsub a\isactrlsub c\isactrlsub e{\isacharat}{\kern0pt}pre{\isacharparenright}{\kern0pt}{\isachardoublequoteclose}\ {\isadigit{5}}{\isadigit{0}}{\isacharparenright}{\kern0pt}\ \isakeywordTWO{where}\isanewline}%
\SNIP{definition:dotNamespace---at-pre-2}{%
\ \ {\isachardoublequoteopen}{\isacharparenleft}{\kern0pt}X{\isacharparenright}{\kern0pt}{\isachardot}{\kern0pt}id\isactrlsub N\isactrlsub a\isactrlsub m\isactrlsub e\isactrlsub s\isactrlsub p\isactrlsub a\isactrlsub c\isactrlsub e{\isacharat}{\kern0pt}pre\ {\isasymequiv}\ eval{\isacharunderscore}{\kern0pt}extract\ X\isanewline}%
\SNIP{definition:dotNamespace---at-pre-3}{%
\ \ \ \ \ \ \ \ \ \ \ \ \ \ \ \ \ \ \ \ \ \ \ \ {\isacharparenleft}{\kern0pt}deref{\isacharunderscore}{\kern0pt}oid\isactrlsub N\isactrlsub a\isactrlsub m\isactrlsub e\isactrlsub s\isactrlsub p\isactrlsub a\isactrlsub c\isactrlsub e\ pre\isactrlsub s\isactrlsub t\isactrlsub a\isactrlsub t\isactrlsub e\isanewline}%
\SNIP{definition:dotNamespace---at-pre-4}{%
\ \ \ \ \ \ \ \ \ \ \ \ \ \ \ \ \ \ \ \ \ \ \ \ \ \ {\isacharparenleft}{\kern0pt}select\isactrlsub N\isactrlsub a\isactrlsub m\isactrlsub e\isactrlsub s\isactrlsub p\isactrlsub a\isactrlsub c\isactrlsub e{\isasymI}{\isasymD}\ reconst\isactrlsub {\isasymT}\isactrlsub {\isacharunderscore}{\kern0pt}\isactrlsub b\isactrlsub a\isactrlsub s\isactrlsub e{\isacharparenright}{\kern0pt}{\isacharparenright}{\kern0pt}{\isachardoublequoteclose}}%
\SNIP{definition:dotNamespace-----at-pre-0}{%
\setisabellecontext{Brake{\isacharunderscore}{\kern0pt}System}%
\isakeywordONE{definition}\isamarkupfalse%
\ dot\isactrlsub N\isactrlsub a\isactrlsub m\isactrlsub e\isactrlsub s\isactrlsub p\isactrlsub a\isactrlsub c\isactrlsub e{\isasymN}{\isasymA}{\isasymM}{\isasymE}{\isacharunderscore}{\kern0pt}at{\isacharunderscore}{\kern0pt}pre\ {\isacharcolon}{\kern0pt}{\isacharcolon}{\kern0pt}\ {\isachardoublequoteopen}Namespace\ {\isasymRightarrow}\ String{\isachardoublequoteclose}\isanewline}%
\SNIP{definition:dotNamespace-----at-pre-1}{%
\ \ \ \ \ \ \ \ \ \ \ \ \ \ {\isacharparenleft}{\kern0pt}{\isachardoublequoteopen}{\isacharparenleft}{\kern0pt}{\isadigit{1}}{\isacharparenleft}{\kern0pt}{\isacharunderscore}{\kern0pt}{\isacharparenright}{\kern0pt}{\isachardot}{\kern0pt}name\isactrlsub N\isactrlsub a\isactrlsub m\isactrlsub e\isactrlsub s\isactrlsub p\isactrlsub a\isactrlsub c\isactrlsub e{\isacharat}{\kern0pt}pre{\isacharparenright}{\kern0pt}{\isachardoublequoteclose}\ {\isadigit{5}}{\isadigit{0}}{\isacharparenright}{\kern0pt}\ \isakeywordTWO{where}\isanewline}%
\SNIP{definition:dotNamespace-----at-pre-2}{%
\ \ {\isachardoublequoteopen}{\isacharparenleft}{\kern0pt}X{\isacharparenright}{\kern0pt}{\isachardot}{\kern0pt}name\isactrlsub N\isactrlsub a\isactrlsub m\isactrlsub e\isactrlsub s\isactrlsub p\isactrlsub a\isactrlsub c\isactrlsub e{\isacharat}{\kern0pt}pre\ {\isasymequiv}\ eval{\isacharunderscore}{\kern0pt}extract\ X\isanewline}%
\SNIP{definition:dotNamespace-----at-pre-3}{%
\ \ \ \ \ \ \ \ \ \ \ \ \ \ \ \ \ \ \ \ \ \ \ \ {\isacharparenleft}{\kern0pt}deref{\isacharunderscore}{\kern0pt}oid\isactrlsub N\isactrlsub a\isactrlsub m\isactrlsub e\isactrlsub s\isactrlsub p\isactrlsub a\isactrlsub c\isactrlsub e\ pre\isactrlsub s\isactrlsub t\isactrlsub a\isactrlsub t\isactrlsub e\isanewline}%
\SNIP{definition:dotNamespace-----at-pre-4}{%
\ \ \ \ \ \ \ \ \ \ \ \ \ \ \ \ \ \ \ \ \ \ \ \ \ \ {\isacharparenleft}{\kern0pt}select\isactrlsub N\isactrlsub a\isactrlsub m\isactrlsub e\isactrlsub s\isactrlsub p\isactrlsub a\isactrlsub c\isactrlsub e{\isasymN}{\isasymA}{\isasymM}{\isasymE}\ reconst\isactrlsub {\isasymT}\isactrlsub {\isacharunderscore}{\kern0pt}\isactrlsub b\isactrlsub a\isactrlsub s\isactrlsub e{\isacharparenright}{\kern0pt}{\isacharparenright}{\kern0pt}{\isachardoublequoteclose}}%
\SNIP{definition:dotNamespace------------at-pre-0}{%
\setisabellecontext{Brake{\isacharunderscore}{\kern0pt}System}%
\isakeywordONE{definition}\isamarkupfalse%
\ dot\isactrlsub N\isactrlsub a\isactrlsub m\isactrlsub e\isactrlsub s\isactrlsub p\isactrlsub a\isactrlsub c\isactrlsub e{\isasymD}{\isasymE}{\isasymS}{\isasymC}{\isasymR}{\isasymI}{\isasymP}{\isasymT}{\isasymI}{\isasymO}{\isasymN}{\isacharunderscore}{\kern0pt}at{\isacharunderscore}{\kern0pt}pre\ {\isacharcolon}{\kern0pt}{\isacharcolon}{\kern0pt}\ {\isachardoublequoteopen}Namespace\ {\isasymRightarrow}\ String{\isachardoublequoteclose}\isanewline}%
\SNIP{definition:dotNamespace------------at-pre-1}{%
\ \ \ \ \ \ \ \ \ \ \ \ \ \ {\isacharparenleft}{\kern0pt}{\isachardoublequoteopen}{\isacharparenleft}{\kern0pt}{\isadigit{1}}{\isacharparenleft}{\kern0pt}{\isacharunderscore}{\kern0pt}{\isacharparenright}{\kern0pt}{\isachardot}{\kern0pt}description\isactrlsub N\isactrlsub a\isactrlsub m\isactrlsub e\isactrlsub s\isactrlsub p\isactrlsub a\isactrlsub c\isactrlsub e{\isacharat}{\kern0pt}pre{\isacharparenright}{\kern0pt}{\isachardoublequoteclose}\ {\isadigit{5}}{\isadigit{0}}{\isacharparenright}{\kern0pt}\ \isakeywordTWO{where}\isanewline}%
\SNIP{definition:dotNamespace------------at-pre-2}{%
\ \ {\isachardoublequoteopen}{\isacharparenleft}{\kern0pt}X{\isacharparenright}{\kern0pt}{\isachardot}{\kern0pt}description\isactrlsub N\isactrlsub a\isactrlsub m\isactrlsub e\isactrlsub s\isactrlsub p\isactrlsub a\isactrlsub c\isactrlsub e{\isacharat}{\kern0pt}pre\ {\isasymequiv}\ eval{\isacharunderscore}{\kern0pt}extract\ X\isanewline}%
\SNIP{definition:dotNamespace------------at-pre-3}{%
\ \ \ \ \ \ \ \ \ \ \ \ \ \ \ \ \ \ \ \ \ \ \ \ {\isacharparenleft}{\kern0pt}deref{\isacharunderscore}{\kern0pt}oid\isactrlsub N\isactrlsub a\isactrlsub m\isactrlsub e\isactrlsub s\isactrlsub p\isactrlsub a\isactrlsub c\isactrlsub e\ pre\isactrlsub s\isactrlsub t\isactrlsub a\isactrlsub t\isactrlsub e\isanewline}%
\SNIP{definition:dotNamespace------------at-pre-4}{%
\ \ \ \ \ \ \ \ \ \ \ \ \ \ \ \ \ \ \ \ \ \ \ \ \ \ {\isacharparenleft}{\kern0pt}select\isactrlsub N\isactrlsub a\isactrlsub m\isactrlsub e\isactrlsub s\isactrlsub p\isactrlsub a\isactrlsub c\isactrlsub e{\isasymD}{\isasymE}{\isasymS}{\isasymC}{\isasymR}{\isasymI}{\isasymP}{\isasymT}{\isasymI}{\isasymO}{\isasymN}\ reconst\isactrlsub {\isasymT}\isactrlsub {\isacharunderscore}{\kern0pt}\isactrlsub b\isactrlsub a\isactrlsub s\isactrlsub e{\isacharparenright}{\kern0pt}{\isacharparenright}{\kern0pt}{\isachardoublequoteclose}}%
\SNIP{definition:dotNamespace-----------at-pre-0}{%
\setisabellecontext{Brake{\isacharunderscore}{\kern0pt}System}%
\isakeywordONE{definition}\isamarkupfalse%
\ dot\isactrlsub N\isactrlsub a\isactrlsub m\isactrlsub e\isactrlsub s\isactrlsub p\isactrlsub a\isactrlsub c\isactrlsub e{\isasymP}{\isasymA}{\isasymR}{\isasymA}{\isasymM}{\isasymE}{\isasymT}{\isasymE}{\isasymR}{\isasymS}{\isacharunderscore}{\kern0pt}at{\isacharunderscore}{\kern0pt}pre\ {\isacharcolon}{\kern0pt}{\isacharcolon}{\kern0pt}\ {\isachardoublequoteopen}Namespace\ {\isasymRightarrow}\ Set{\isacharunderscore}{\kern0pt}Parameter{\isachardoublequoteclose}\isanewline}%
\SNIP{definition:dotNamespace-----------at-pre-1}{%
\ \ \ \ \ \ \ \ \ \ \ \ \ \ {\isacharparenleft}{\kern0pt}{\isachardoublequoteopen}{\isacharparenleft}{\kern0pt}{\isadigit{1}}{\isacharparenleft}{\kern0pt}{\isacharunderscore}{\kern0pt}{\isacharparenright}{\kern0pt}{\isachardot}{\kern0pt}parameters{\isacharat}{\kern0pt}pre{\isacharparenright}{\kern0pt}{\isachardoublequoteclose}\ {\isadigit{5}}{\isadigit{0}}{\isacharparenright}{\kern0pt}\ \isakeywordTWO{where}\isanewline}%
\SNIP{definition:dotNamespace-----------at-pre-2}{%
\ \ {\isachardoublequoteopen}{\isacharparenleft}{\kern0pt}X{\isacharparenright}{\kern0pt}{\isachardot}{\kern0pt}parameters{\isacharat}{\kern0pt}pre\ {\isasymequiv}\ eval{\isacharunderscore}{\kern0pt}extract\ X\isanewline}%
\SNIP{definition:dotNamespace-----------at-pre-3}{%
\ \ \ \ \ \ \ \ \ \ \ \ \ \ \ \ \ \ \ \ \ \ \ \ {\isacharparenleft}{\kern0pt}deref{\isacharunderscore}{\kern0pt}oid\isactrlsub N\isactrlsub a\isactrlsub m\isactrlsub e\isactrlsub s\isactrlsub p\isactrlsub a\isactrlsub c\isactrlsub e\ pre\isactrlsub s\isactrlsub t\isactrlsub a\isactrlsub t\isactrlsub e\isanewline}%
\SNIP{definition:dotNamespace-----------at-pre-4}{%
\ \ \ \ \ \ \ \ \ \ \ \ \ \ \ \ \ \ \ \ \ \ \ \ \ \ {\isacharparenleft}{\kern0pt}deref{\isacharunderscore}{\kern0pt}assocs\isactrlsub {\isadigit{2}}{\isasymP}{\isasymA}{\isasymR}{\isasymA}{\isasymM}{\isasymE}{\isasymT}{\isasymE}{\isasymR}{\isasymS}\ pre\isactrlsub s\isactrlsub t\isactrlsub a\isactrlsub t\isactrlsub e\isanewline}%
\SNIP{definition:dotNamespace-----------at-pre-5}{%
\ \ \ \ \ \ \ \ \ \ \ \ \ \ \ \ \ \ \ \ \ \ \ \ \ \ \ \ {\isacharparenleft}{\kern0pt}select\isactrlsub N\isactrlsub a\isactrlsub m\isactrlsub e\isactrlsub s\isactrlsub p\isactrlsub a\isactrlsub c\isactrlsub e{\isasymP}{\isasymA}{\isasymR}{\isasymA}{\isasymM}{\isasymE}{\isasymT}{\isasymE}{\isasymR}{\isasymS}\isanewline}%
\SNIP{definition:dotNamespace-----------at-pre-6}{%
\ \ \ \ \ \ \ \ \ \ \ \ \ \ \ \ \ \ \ \ \ \ \ \ \ \ \ \ \ \ {\isacharparenleft}{\kern0pt}deref{\isacharunderscore}{\kern0pt}oid\isactrlsub P\isactrlsub a\isactrlsub r\isactrlsub a\isactrlsub m\isactrlsub e\isactrlsub t\isactrlsub e\isactrlsub r\ pre\isactrlsub s\isactrlsub t\isactrlsub a\isactrlsub t\isactrlsub e{\isacharparenright}{\kern0pt}{\isacharparenright}{\kern0pt}{\isacharparenright}{\kern0pt}{\isacharparenright}{\kern0pt}{\isachardoublequoteclose}}%
\SNIP{definition:dotNumericParameter---0}{%
\setisabellecontext{Brake{\isacharunderscore}{\kern0pt}System}%
\isakeywordONE{definition}\isamarkupfalse%
\ dot\isactrlsub N\isactrlsub u\isactrlsub m\isactrlsub e\isactrlsub r\isactrlsub i\isactrlsub c\isactrlsub P\isactrlsub a\isactrlsub r\isactrlsub a\isactrlsub m\isactrlsub e\isactrlsub t\isactrlsub e\isactrlsub r{\isasymI}{\isasymD}\ {\isacharcolon}{\kern0pt}{\isacharcolon}{\kern0pt}\ {\isachardoublequoteopen}NumericParameter\ {\isasymRightarrow}\ String{\isachardoublequoteclose}\isanewline}%
\SNIP{definition:dotNumericParameter---1}{%
\ \ \ \ \ \ \ \ \ \ \ \ \ \ {\isacharparenleft}{\kern0pt}{\isachardoublequoteopen}{\isacharparenleft}{\kern0pt}{\isadigit{1}}{\isacharparenleft}{\kern0pt}{\isacharunderscore}{\kern0pt}{\isacharparenright}{\kern0pt}{\isachardot}{\kern0pt}id\isactrlsub N\isactrlsub u\isactrlsub m\isactrlsub e\isactrlsub r\isactrlsub i\isactrlsub c\isactrlsub P\isactrlsub a\isactrlsub r\isactrlsub a\isactrlsub m\isactrlsub e\isactrlsub t\isactrlsub e\isactrlsub r{\isacharparenright}{\kern0pt}{\isachardoublequoteclose}\ {\isadigit{5}}{\isadigit{0}}{\isacharparenright}{\kern0pt}\ \isakeywordTWO{where}\isanewline}%
\SNIP{definition:dotNumericParameter---2}{%
\ \ {\isachardoublequoteopen}{\isacharparenleft}{\kern0pt}X{\isacharparenright}{\kern0pt}{\isachardot}{\kern0pt}id\isactrlsub N\isactrlsub u\isactrlsub m\isactrlsub e\isactrlsub r\isactrlsub i\isactrlsub c\isactrlsub P\isactrlsub a\isactrlsub r\isactrlsub a\isactrlsub m\isactrlsub e\isactrlsub t\isactrlsub e\isactrlsub r\ {\isasymequiv}\ eval{\isacharunderscore}{\kern0pt}extract\ X\isanewline}%
\SNIP{definition:dotNumericParameter---3}{%
\ \ \ \ \ \ \ \ \ \ \ \ \ \ \ \ \ \ \ \ \ \ \ \ {\isacharparenleft}{\kern0pt}deref{\isacharunderscore}{\kern0pt}oid\isactrlsub N\isactrlsub u\isactrlsub m\isactrlsub e\isactrlsub r\isactrlsub i\isactrlsub c\isactrlsub P\isactrlsub a\isactrlsub r\isactrlsub a\isactrlsub m\isactrlsub e\isactrlsub t\isactrlsub e\isactrlsub r\ post\isactrlsub s\isactrlsub t\isactrlsub a\isactrlsub t\isactrlsub e\isanewline}%
\SNIP{definition:dotNumericParameter---4}{%
\ \ \ \ \ \ \ \ \ \ \ \ \ \ \ \ \ \ \ \ \ \ \ \ \ \ {\isacharparenleft}{\kern0pt}select\isactrlsub N\isactrlsub u\isactrlsub m\isactrlsub e\isactrlsub r\isactrlsub i\isactrlsub c\isactrlsub P\isactrlsub a\isactrlsub r\isactrlsub a\isactrlsub m\isactrlsub e\isactrlsub t\isactrlsub e\isactrlsub r{\isasymI}{\isasymD}\ reconst\isactrlsub {\isasymT}\isactrlsub {\isacharunderscore}{\kern0pt}\isactrlsub b\isactrlsub a\isactrlsub s\isactrlsub e{\isacharparenright}{\kern0pt}{\isacharparenright}{\kern0pt}{\isachardoublequoteclose}}%
\SNIP{definition:dotNumericParameter-----0}{%
\setisabellecontext{Brake{\isacharunderscore}{\kern0pt}System}%
\isakeywordONE{definition}\isamarkupfalse%
\ dot\isactrlsub N\isactrlsub u\isactrlsub m\isactrlsub e\isactrlsub r\isactrlsub i\isactrlsub c\isactrlsub P\isactrlsub a\isactrlsub r\isactrlsub a\isactrlsub m\isactrlsub e\isactrlsub t\isactrlsub e\isactrlsub r{\isasymN}{\isasymA}{\isasymM}{\isasymE}\ {\isacharcolon}{\kern0pt}{\isacharcolon}{\kern0pt}\ {\isachardoublequoteopen}NumericParameter\ {\isasymRightarrow}\ String{\isachardoublequoteclose}\isanewline}%
\SNIP{definition:dotNumericParameter-----1}{%
\ \ \ \ \ \ \ \ \ \ \ \ \ \ {\isacharparenleft}{\kern0pt}{\isachardoublequoteopen}{\isacharparenleft}{\kern0pt}{\isadigit{1}}{\isacharparenleft}{\kern0pt}{\isacharunderscore}{\kern0pt}{\isacharparenright}{\kern0pt}{\isachardot}{\kern0pt}name\isactrlsub N\isactrlsub u\isactrlsub m\isactrlsub e\isactrlsub r\isactrlsub i\isactrlsub c\isactrlsub P\isactrlsub a\isactrlsub r\isactrlsub a\isactrlsub m\isactrlsub e\isactrlsub t\isactrlsub e\isactrlsub r{\isacharparenright}{\kern0pt}{\isachardoublequoteclose}\ {\isadigit{5}}{\isadigit{0}}{\isacharparenright}{\kern0pt}\ \isakeywordTWO{where}\isanewline}%
\SNIP{definition:dotNumericParameter-----2}{%
\ \ {\isachardoublequoteopen}{\isacharparenleft}{\kern0pt}X{\isacharparenright}{\kern0pt}{\isachardot}{\kern0pt}name\isactrlsub N\isactrlsub u\isactrlsub m\isactrlsub e\isactrlsub r\isactrlsub i\isactrlsub c\isactrlsub P\isactrlsub a\isactrlsub r\isactrlsub a\isactrlsub m\isactrlsub e\isactrlsub t\isactrlsub e\isactrlsub r\ {\isasymequiv}\ eval{\isacharunderscore}{\kern0pt}extract\ X\isanewline}%
\SNIP{definition:dotNumericParameter-----3}{%
\ \ \ \ \ \ \ \ \ \ \ \ \ \ \ \ \ \ \ \ \ \ \ \ {\isacharparenleft}{\kern0pt}deref{\isacharunderscore}{\kern0pt}oid\isactrlsub N\isactrlsub u\isactrlsub m\isactrlsub e\isactrlsub r\isactrlsub i\isactrlsub c\isactrlsub P\isactrlsub a\isactrlsub r\isactrlsub a\isactrlsub m\isactrlsub e\isactrlsub t\isactrlsub e\isactrlsub r\ post\isactrlsub s\isactrlsub t\isactrlsub a\isactrlsub t\isactrlsub e\isanewline}%
\SNIP{definition:dotNumericParameter-----4}{%
\ \ \ \ \ \ \ \ \ \ \ \ \ \ \ \ \ \ \ \ \ \ \ \ \ \ {\isacharparenleft}{\kern0pt}select\isactrlsub N\isactrlsub u\isactrlsub m\isactrlsub e\isactrlsub r\isactrlsub i\isactrlsub c\isactrlsub P\isactrlsub a\isactrlsub r\isactrlsub a\isactrlsub m\isactrlsub e\isactrlsub t\isactrlsub e\isactrlsub r{\isasymN}{\isasymA}{\isasymM}{\isasymE}\ reconst\isactrlsub {\isasymT}\isactrlsub {\isacharunderscore}{\kern0pt}\isactrlsub b\isactrlsub a\isactrlsub s\isactrlsub e{\isacharparenright}{\kern0pt}{\isacharparenright}{\kern0pt}{\isachardoublequoteclose}}%
\SNIP{definition:dotNumericParameter------------0}{%
\setisabellecontext{Brake{\isacharunderscore}{\kern0pt}System}%
\isakeywordONE{definition}\isamarkupfalse%
\ dot\isactrlsub N\isactrlsub u\isactrlsub m\isactrlsub e\isactrlsub r\isactrlsub i\isactrlsub c\isactrlsub P\isactrlsub a\isactrlsub r\isactrlsub a\isactrlsub m\isactrlsub e\isactrlsub t\isactrlsub e\isactrlsub r{\isasymD}{\isasymE}{\isasymS}{\isasymC}{\isasymR}{\isasymI}{\isasymP}{\isasymT}{\isasymI}{\isasymO}{\isasymN}\ {\isacharcolon}{\kern0pt}{\isacharcolon}{\kern0pt}\isanewline}%
\SNIP{definition:dotNumericParameter------------1}{%
\ \ {\isachardoublequoteopen}NumericParameter\ {\isasymRightarrow}\ String{\isachardoublequoteclose}\isanewline}%
\SNIP{definition:dotNumericParameter------------2}{%
\ \ \ \ \ \ \ \ \ \ \ \ \ \ {\isacharparenleft}{\kern0pt}{\isachardoublequoteopen}{\isacharparenleft}{\kern0pt}{\isadigit{1}}{\isacharparenleft}{\kern0pt}{\isacharunderscore}{\kern0pt}{\isacharparenright}{\kern0pt}{\isachardot}{\kern0pt}description\isactrlsub N\isactrlsub u\isactrlsub m\isactrlsub e\isactrlsub r\isactrlsub i\isactrlsub c\isactrlsub P\isactrlsub a\isactrlsub r\isactrlsub a\isactrlsub m\isactrlsub e\isactrlsub t\isactrlsub e\isactrlsub r{\isacharparenright}{\kern0pt}{\isachardoublequoteclose}\ {\isadigit{5}}{\isadigit{0}}{\isacharparenright}{\kern0pt}\ \isakeywordTWO{where}\isanewline}%
\SNIP{definition:dotNumericParameter------------3}{%
\ \ {\isachardoublequoteopen}{\isacharparenleft}{\kern0pt}X{\isacharparenright}{\kern0pt}{\isachardot}{\kern0pt}description\isactrlsub N\isactrlsub u\isactrlsub m\isactrlsub e\isactrlsub r\isactrlsub i\isactrlsub c\isactrlsub P\isactrlsub a\isactrlsub r\isactrlsub a\isactrlsub m\isactrlsub e\isactrlsub t\isactrlsub e\isactrlsub r\ {\isasymequiv}\ eval{\isacharunderscore}{\kern0pt}extract\ X\isanewline}%
\SNIP{definition:dotNumericParameter------------4}{%
\ \ \ \ \ \ \ \ \ \ \ \ \ \ \ \ \ \ \ \ \ \ \ \ {\isacharparenleft}{\kern0pt}deref{\isacharunderscore}{\kern0pt}oid\isactrlsub N\isactrlsub u\isactrlsub m\isactrlsub e\isactrlsub r\isactrlsub i\isactrlsub c\isactrlsub P\isactrlsub a\isactrlsub r\isactrlsub a\isactrlsub m\isactrlsub e\isactrlsub t\isactrlsub e\isactrlsub r\ post\isactrlsub s\isactrlsub t\isactrlsub a\isactrlsub t\isactrlsub e\isanewline}%
\SNIP{definition:dotNumericParameter------------5}{%
\ \ \ \ \ \ \ \ \ \ \ \ \ \ \ \ \ \ \ \ \ \ \ \ \ \ {\isacharparenleft}{\kern0pt}select\isactrlsub N\isactrlsub u\isactrlsub m\isactrlsub e\isactrlsub r\isactrlsub i\isactrlsub c\isactrlsub P\isactrlsub a\isactrlsub r\isactrlsub a\isactrlsub m\isactrlsub e\isactrlsub t\isactrlsub e\isactrlsub r{\isasymD}{\isasymE}{\isasymS}{\isasymC}{\isasymR}{\isasymI}{\isasymP}{\isasymT}{\isasymI}{\isasymO}{\isasymN}\ reconst\isactrlsub {\isasymT}\isactrlsub {\isacharunderscore}{\kern0pt}\isactrlsub b\isactrlsub a\isactrlsub s\isactrlsub e{\isacharparenright}{\kern0pt}{\isacharparenright}{\kern0pt}{\isachardoublequoteclose}}%
\SNIP{definition:dotNumericParameter------0}{%
\setisabellecontext{Brake{\isacharunderscore}{\kern0pt}System}%
\isakeywordONE{definition}\isamarkupfalse%
\ dot\isactrlsub N\isactrlsub u\isactrlsub m\isactrlsub e\isactrlsub r\isactrlsub i\isactrlsub c\isactrlsub P\isactrlsub a\isactrlsub r\isactrlsub a\isactrlsub m\isactrlsub e\isactrlsub t\isactrlsub e\isactrlsub r{\isasymV}{\isasymA}{\isasymL}{\isasymU}{\isasymE}\ {\isacharcolon}{\kern0pt}{\isacharcolon}{\kern0pt}\ {\isachardoublequoteopen}NumericParameter\ {\isasymRightarrow}\ Real{\isachardoublequoteclose}\isanewline}%
\SNIP{definition:dotNumericParameter------1}{%
\ \ \ \ \ \ \ \ \ \ \ \ \ \ {\isacharparenleft}{\kern0pt}{\isachardoublequoteopen}{\isacharparenleft}{\kern0pt}{\isadigit{1}}{\isacharparenleft}{\kern0pt}{\isacharunderscore}{\kern0pt}{\isacharparenright}{\kern0pt}{\isachardot}{\kern0pt}value\isactrlsub N\isactrlsub u\isactrlsub m\isactrlsub e\isactrlsub r\isactrlsub i\isactrlsub c\isactrlsub P\isactrlsub a\isactrlsub r\isactrlsub a\isactrlsub m\isactrlsub e\isactrlsub t\isactrlsub e\isactrlsub r{\isacharparenright}{\kern0pt}{\isachardoublequoteclose}\ {\isadigit{5}}{\isadigit{0}}{\isacharparenright}{\kern0pt}\ \isakeywordTWO{where}\isanewline}%
\SNIP{definition:dotNumericParameter------2}{%
\ \ {\isachardoublequoteopen}{\isacharparenleft}{\kern0pt}X{\isacharparenright}{\kern0pt}{\isachardot}{\kern0pt}value\isactrlsub N\isactrlsub u\isactrlsub m\isactrlsub e\isactrlsub r\isactrlsub i\isactrlsub c\isactrlsub P\isactrlsub a\isactrlsub r\isactrlsub a\isactrlsub m\isactrlsub e\isactrlsub t\isactrlsub e\isactrlsub r\ {\isasymequiv}\ eval{\isacharunderscore}{\kern0pt}extract\ X\isanewline}%
\SNIP{definition:dotNumericParameter------3}{%
\ \ \ \ \ \ \ \ \ \ \ \ \ \ \ \ \ \ \ \ \ \ \ \ {\isacharparenleft}{\kern0pt}deref{\isacharunderscore}{\kern0pt}oid\isactrlsub N\isactrlsub u\isactrlsub m\isactrlsub e\isactrlsub r\isactrlsub i\isactrlsub c\isactrlsub P\isactrlsub a\isactrlsub r\isactrlsub a\isactrlsub m\isactrlsub e\isactrlsub t\isactrlsub e\isactrlsub r\ post\isactrlsub s\isactrlsub t\isactrlsub a\isactrlsub t\isactrlsub e\isanewline}%
\SNIP{definition:dotNumericParameter------4}{%
\ \ \ \ \ \ \ \ \ \ \ \ \ \ \ \ \ \ \ \ \ \ \ \ \ \ {\isacharparenleft}{\kern0pt}select\isactrlsub N\isactrlsub u\isactrlsub m\isactrlsub e\isactrlsub r\isactrlsub i\isactrlsub c\isactrlsub P\isactrlsub a\isactrlsub r\isactrlsub a\isactrlsub m\isactrlsub e\isactrlsub t\isactrlsub e\isactrlsub r{\isasymV}{\isasymA}{\isasymL}{\isasymU}{\isasymE}\ reconst\isactrlsub {\isasymT}\isactrlsub {\isacharunderscore}{\kern0pt}\isactrlsub b\isactrlsub a\isactrlsub s\isactrlsub e{\isacharparenright}{\kern0pt}{\isacharparenright}{\kern0pt}{\isachardoublequoteclose}}%
\SNIP{definition:dotNumericParameter-----0}{%
\setisabellecontext{Brake{\isacharunderscore}{\kern0pt}System}%
\isakeywordONE{definition}\isamarkupfalse%
\ dot\isactrlsub N\isactrlsub u\isactrlsub m\isactrlsub e\isactrlsub r\isactrlsub i\isactrlsub c\isactrlsub P\isactrlsub a\isactrlsub r\isactrlsub a\isactrlsub m\isactrlsub e\isactrlsub t\isactrlsub e\isactrlsub r{\isasymU}{\isasymN}{\isasymI}{\isasymT}\ {\isacharcolon}{\kern0pt}{\isacharcolon}{\kern0pt}\ {\isachardoublequoteopen}NumericParameter\ {\isasymRightarrow}\ String{\isachardoublequoteclose}\isanewline}%
\SNIP{definition:dotNumericParameter-----1}{%
\ \ \ \ \ \ \ \ \ \ \ \ \ \ {\isacharparenleft}{\kern0pt}{\isachardoublequoteopen}{\isacharparenleft}{\kern0pt}{\isadigit{1}}{\isacharparenleft}{\kern0pt}{\isacharunderscore}{\kern0pt}{\isacharparenright}{\kern0pt}{\isachardot}{\kern0pt}unit\isactrlsub N\isactrlsub u\isactrlsub m\isactrlsub e\isactrlsub r\isactrlsub i\isactrlsub c\isactrlsub P\isactrlsub a\isactrlsub r\isactrlsub a\isactrlsub m\isactrlsub e\isactrlsub t\isactrlsub e\isactrlsub r{\isacharparenright}{\kern0pt}{\isachardoublequoteclose}\ {\isadigit{5}}{\isadigit{0}}{\isacharparenright}{\kern0pt}\ \isakeywordTWO{where}\isanewline}%
\SNIP{definition:dotNumericParameter-----2}{%
\ \ {\isachardoublequoteopen}{\isacharparenleft}{\kern0pt}X{\isacharparenright}{\kern0pt}{\isachardot}{\kern0pt}unit\isactrlsub N\isactrlsub u\isactrlsub m\isactrlsub e\isactrlsub r\isactrlsub i\isactrlsub c\isactrlsub P\isactrlsub a\isactrlsub r\isactrlsub a\isactrlsub m\isactrlsub e\isactrlsub t\isactrlsub e\isactrlsub r\ {\isasymequiv}\ eval{\isacharunderscore}{\kern0pt}extract\ X\isanewline}%
\SNIP{definition:dotNumericParameter-----3}{%
\ \ \ \ \ \ \ \ \ \ \ \ \ \ \ \ \ \ \ \ \ \ \ \ {\isacharparenleft}{\kern0pt}deref{\isacharunderscore}{\kern0pt}oid\isactrlsub N\isactrlsub u\isactrlsub m\isactrlsub e\isactrlsub r\isactrlsub i\isactrlsub c\isactrlsub P\isactrlsub a\isactrlsub r\isactrlsub a\isactrlsub m\isactrlsub e\isactrlsub t\isactrlsub e\isactrlsub r\ post\isactrlsub s\isactrlsub t\isactrlsub a\isactrlsub t\isactrlsub e\isanewline}%
\SNIP{definition:dotNumericParameter-----4}{%
\ \ \ \ \ \ \ \ \ \ \ \ \ \ \ \ \ \ \ \ \ \ \ \ \ \ {\isacharparenleft}{\kern0pt}select\isactrlsub N\isactrlsub u\isactrlsub m\isactrlsub e\isactrlsub r\isactrlsub i\isactrlsub c\isactrlsub P\isactrlsub a\isactrlsub r\isactrlsub a\isactrlsub m\isactrlsub e\isactrlsub t\isactrlsub e\isactrlsub r{\isasymU}{\isasymN}{\isasymI}{\isasymT}\ reconst\isactrlsub {\isasymT}\isactrlsub {\isacharunderscore}{\kern0pt}\isactrlsub b\isactrlsub a\isactrlsub s\isactrlsub e{\isacharparenright}{\kern0pt}{\isacharparenright}{\kern0pt}{\isachardoublequoteclose}}%
\SNIP{definition:dotNumericParameter---at-pre-0}{%
\setisabellecontext{Brake{\isacharunderscore}{\kern0pt}System}%
\isakeywordONE{definition}\isamarkupfalse%
\ dot\isactrlsub N\isactrlsub u\isactrlsub m\isactrlsub e\isactrlsub r\isactrlsub i\isactrlsub c\isactrlsub P\isactrlsub a\isactrlsub r\isactrlsub a\isactrlsub m\isactrlsub e\isactrlsub t\isactrlsub e\isactrlsub r{\isasymI}{\isasymD}{\isacharunderscore}{\kern0pt}at{\isacharunderscore}{\kern0pt}pre\ {\isacharcolon}{\kern0pt}{\isacharcolon}{\kern0pt}\ {\isachardoublequoteopen}NumericParameter\ {\isasymRightarrow}\ String{\isachardoublequoteclose}\isanewline}%
\SNIP{definition:dotNumericParameter---at-pre-1}{%
\ \ \ \ \ \ \ \ \ \ \ \ \ \ {\isacharparenleft}{\kern0pt}{\isachardoublequoteopen}{\isacharparenleft}{\kern0pt}{\isadigit{1}}{\isacharparenleft}{\kern0pt}{\isacharunderscore}{\kern0pt}{\isacharparenright}{\kern0pt}{\isachardot}{\kern0pt}id\isactrlsub N\isactrlsub u\isactrlsub m\isactrlsub e\isactrlsub r\isactrlsub i\isactrlsub c\isactrlsub P\isactrlsub a\isactrlsub r\isactrlsub a\isactrlsub m\isactrlsub e\isactrlsub t\isactrlsub e\isactrlsub r{\isacharat}{\kern0pt}pre{\isacharparenright}{\kern0pt}{\isachardoublequoteclose}\ {\isadigit{5}}{\isadigit{0}}{\isacharparenright}{\kern0pt}\ \isakeywordTWO{where}\isanewline}%
\SNIP{definition:dotNumericParameter---at-pre-2}{%
\ \ {\isachardoublequoteopen}{\isacharparenleft}{\kern0pt}X{\isacharparenright}{\kern0pt}{\isachardot}{\kern0pt}id\isactrlsub N\isactrlsub u\isactrlsub m\isactrlsub e\isactrlsub r\isactrlsub i\isactrlsub c\isactrlsub P\isactrlsub a\isactrlsub r\isactrlsub a\isactrlsub m\isactrlsub e\isactrlsub t\isactrlsub e\isactrlsub r{\isacharat}{\kern0pt}pre\ {\isasymequiv}\ eval{\isacharunderscore}{\kern0pt}extract\ X\isanewline}%
\SNIP{definition:dotNumericParameter---at-pre-3}{%
\ \ \ \ \ \ \ \ \ \ \ \ \ \ \ \ \ \ \ \ \ \ \ \ {\isacharparenleft}{\kern0pt}deref{\isacharunderscore}{\kern0pt}oid\isactrlsub N\isactrlsub u\isactrlsub m\isactrlsub e\isactrlsub r\isactrlsub i\isactrlsub c\isactrlsub P\isactrlsub a\isactrlsub r\isactrlsub a\isactrlsub m\isactrlsub e\isactrlsub t\isactrlsub e\isactrlsub r\ pre\isactrlsub s\isactrlsub t\isactrlsub a\isactrlsub t\isactrlsub e\isanewline}%
\SNIP{definition:dotNumericParameter---at-pre-4}{%
\ \ \ \ \ \ \ \ \ \ \ \ \ \ \ \ \ \ \ \ \ \ \ \ \ \ {\isacharparenleft}{\kern0pt}select\isactrlsub N\isactrlsub u\isactrlsub m\isactrlsub e\isactrlsub r\isactrlsub i\isactrlsub c\isactrlsub P\isactrlsub a\isactrlsub r\isactrlsub a\isactrlsub m\isactrlsub e\isactrlsub t\isactrlsub e\isactrlsub r{\isasymI}{\isasymD}\ reconst\isactrlsub {\isasymT}\isactrlsub {\isacharunderscore}{\kern0pt}\isactrlsub b\isactrlsub a\isactrlsub s\isactrlsub e{\isacharparenright}{\kern0pt}{\isacharparenright}{\kern0pt}{\isachardoublequoteclose}}%
\SNIP{definition:dotNumericParameter-----at-pre-0}{%
\setisabellecontext{Brake{\isacharunderscore}{\kern0pt}System}%
\isakeywordONE{definition}\isamarkupfalse%
\ dot\isactrlsub N\isactrlsub u\isactrlsub m\isactrlsub e\isactrlsub r\isactrlsub i\isactrlsub c\isactrlsub P\isactrlsub a\isactrlsub r\isactrlsub a\isactrlsub m\isactrlsub e\isactrlsub t\isactrlsub e\isactrlsub r{\isasymN}{\isasymA}{\isasymM}{\isasymE}{\isacharunderscore}{\kern0pt}at{\isacharunderscore}{\kern0pt}pre\ {\isacharcolon}{\kern0pt}{\isacharcolon}{\kern0pt}\ {\isachardoublequoteopen}NumericParameter\ {\isasymRightarrow}\ String{\isachardoublequoteclose}\isanewline}%
\SNIP{definition:dotNumericParameter-----at-pre-1}{%
\ \ \ \ \ \ \ \ \ \ \ \ \ \ {\isacharparenleft}{\kern0pt}{\isachardoublequoteopen}{\isacharparenleft}{\kern0pt}{\isadigit{1}}{\isacharparenleft}{\kern0pt}{\isacharunderscore}{\kern0pt}{\isacharparenright}{\kern0pt}{\isachardot}{\kern0pt}name\isactrlsub N\isactrlsub u\isactrlsub m\isactrlsub e\isactrlsub r\isactrlsub i\isactrlsub c\isactrlsub P\isactrlsub a\isactrlsub r\isactrlsub a\isactrlsub m\isactrlsub e\isactrlsub t\isactrlsub e\isactrlsub r{\isacharat}{\kern0pt}pre{\isacharparenright}{\kern0pt}{\isachardoublequoteclose}\ {\isadigit{5}}{\isadigit{0}}{\isacharparenright}{\kern0pt}\ \isakeywordTWO{where}\isanewline}%
\SNIP{definition:dotNumericParameter-----at-pre-2}{%
\ \ {\isachardoublequoteopen}{\isacharparenleft}{\kern0pt}X{\isacharparenright}{\kern0pt}{\isachardot}{\kern0pt}name\isactrlsub N\isactrlsub u\isactrlsub m\isactrlsub e\isactrlsub r\isactrlsub i\isactrlsub c\isactrlsub P\isactrlsub a\isactrlsub r\isactrlsub a\isactrlsub m\isactrlsub e\isactrlsub t\isactrlsub e\isactrlsub r{\isacharat}{\kern0pt}pre\ {\isasymequiv}\ eval{\isacharunderscore}{\kern0pt}extract\ X\isanewline}%
\SNIP{definition:dotNumericParameter-----at-pre-3}{%
\ \ \ \ \ \ \ \ \ \ \ \ \ \ \ \ \ \ \ \ \ \ \ \ {\isacharparenleft}{\kern0pt}deref{\isacharunderscore}{\kern0pt}oid\isactrlsub N\isactrlsub u\isactrlsub m\isactrlsub e\isactrlsub r\isactrlsub i\isactrlsub c\isactrlsub P\isactrlsub a\isactrlsub r\isactrlsub a\isactrlsub m\isactrlsub e\isactrlsub t\isactrlsub e\isactrlsub r\ pre\isactrlsub s\isactrlsub t\isactrlsub a\isactrlsub t\isactrlsub e\isanewline}%
\SNIP{definition:dotNumericParameter-----at-pre-4}{%
\ \ \ \ \ \ \ \ \ \ \ \ \ \ \ \ \ \ \ \ \ \ \ \ \ \ {\isacharparenleft}{\kern0pt}select\isactrlsub N\isactrlsub u\isactrlsub m\isactrlsub e\isactrlsub r\isactrlsub i\isactrlsub c\isactrlsub P\isactrlsub a\isactrlsub r\isactrlsub a\isactrlsub m\isactrlsub e\isactrlsub t\isactrlsub e\isactrlsub r{\isasymN}{\isasymA}{\isasymM}{\isasymE}\ reconst\isactrlsub {\isasymT}\isactrlsub {\isacharunderscore}{\kern0pt}\isactrlsub b\isactrlsub a\isactrlsub s\isactrlsub e{\isacharparenright}{\kern0pt}{\isacharparenright}{\kern0pt}{\isachardoublequoteclose}}%
\SNIP{definition:dotNumericParameter------------at-pre-0}{%
\setisabellecontext{Brake{\isacharunderscore}{\kern0pt}System}%
\isakeywordONE{definition}\isamarkupfalse%
\ dot\isactrlsub N\isactrlsub u\isactrlsub m\isactrlsub e\isactrlsub r\isactrlsub i\isactrlsub c\isactrlsub P\isactrlsub a\isactrlsub r\isactrlsub a\isactrlsub m\isactrlsub e\isactrlsub t\isactrlsub e\isactrlsub r{\isasymD}{\isasymE}{\isasymS}{\isasymC}{\isasymR}{\isasymI}{\isasymP}{\isasymT}{\isasymI}{\isasymO}{\isasymN}{\isacharunderscore}{\kern0pt}at{\isacharunderscore}{\kern0pt}pre\ {\isacharcolon}{\kern0pt}{\isacharcolon}{\kern0pt}\isanewline}%
\SNIP{definition:dotNumericParameter------------at-pre-1}{%
\ \ {\isachardoublequoteopen}NumericParameter\ {\isasymRightarrow}\ String{\isachardoublequoteclose}\isanewline}%
\SNIP{definition:dotNumericParameter------------at-pre-2}{%
\ \ \ \ \ \ \ \ \ \ \ \ \ \ {\isacharparenleft}{\kern0pt}{\isachardoublequoteopen}{\isacharparenleft}{\kern0pt}{\isadigit{1}}{\isacharparenleft}{\kern0pt}{\isacharunderscore}{\kern0pt}{\isacharparenright}{\kern0pt}{\isachardot}{\kern0pt}description\isactrlsub N\isactrlsub u\isactrlsub m\isactrlsub e\isactrlsub r\isactrlsub i\isactrlsub c\isactrlsub P\isactrlsub a\isactrlsub r\isactrlsub a\isactrlsub m\isactrlsub e\isactrlsub t\isactrlsub e\isactrlsub r{\isacharat}{\kern0pt}pre{\isacharparenright}{\kern0pt}{\isachardoublequoteclose}\ {\isadigit{5}}{\isadigit{0}}{\isacharparenright}{\kern0pt}\ \isakeywordTWO{where}\isanewline}%
\SNIP{definition:dotNumericParameter------------at-pre-3}{%
\ \ {\isachardoublequoteopen}{\isacharparenleft}{\kern0pt}X{\isacharparenright}{\kern0pt}{\isachardot}{\kern0pt}description\isactrlsub N\isactrlsub u\isactrlsub m\isactrlsub e\isactrlsub r\isactrlsub i\isactrlsub c\isactrlsub P\isactrlsub a\isactrlsub r\isactrlsub a\isactrlsub m\isactrlsub e\isactrlsub t\isactrlsub e\isactrlsub r{\isacharat}{\kern0pt}pre\ {\isasymequiv}\ eval{\isacharunderscore}{\kern0pt}extract\ X\isanewline}%
\SNIP{definition:dotNumericParameter------------at-pre-4}{%
\ \ \ \ \ \ \ \ \ \ \ \ \ \ \ \ \ \ \ \ \ \ \ \ {\isacharparenleft}{\kern0pt}deref{\isacharunderscore}{\kern0pt}oid\isactrlsub N\isactrlsub u\isactrlsub m\isactrlsub e\isactrlsub r\isactrlsub i\isactrlsub c\isactrlsub P\isactrlsub a\isactrlsub r\isactrlsub a\isactrlsub m\isactrlsub e\isactrlsub t\isactrlsub e\isactrlsub r\ pre\isactrlsub s\isactrlsub t\isactrlsub a\isactrlsub t\isactrlsub e\isanewline}%
\SNIP{definition:dotNumericParameter------------at-pre-5}{%
\ \ \ \ \ \ \ \ \ \ \ \ \ \ \ \ \ \ \ \ \ \ \ \ \ \ {\isacharparenleft}{\kern0pt}select\isactrlsub N\isactrlsub u\isactrlsub m\isactrlsub e\isactrlsub r\isactrlsub i\isactrlsub c\isactrlsub P\isactrlsub a\isactrlsub r\isactrlsub a\isactrlsub m\isactrlsub e\isactrlsub t\isactrlsub e\isactrlsub r{\isasymD}{\isasymE}{\isasymS}{\isasymC}{\isasymR}{\isasymI}{\isasymP}{\isasymT}{\isasymI}{\isasymO}{\isasymN}\ reconst\isactrlsub {\isasymT}\isactrlsub {\isacharunderscore}{\kern0pt}\isactrlsub b\isactrlsub a\isactrlsub s\isactrlsub e{\isacharparenright}{\kern0pt}{\isacharparenright}{\kern0pt}{\isachardoublequoteclose}}%
\SNIP{definition:dotNumericParameter------at-pre-0}{%
\setisabellecontext{Brake{\isacharunderscore}{\kern0pt}System}%
\isakeywordONE{definition}\isamarkupfalse%
\ dot\isactrlsub N\isactrlsub u\isactrlsub m\isactrlsub e\isactrlsub r\isactrlsub i\isactrlsub c\isactrlsub P\isactrlsub a\isactrlsub r\isactrlsub a\isactrlsub m\isactrlsub e\isactrlsub t\isactrlsub e\isactrlsub r{\isasymV}{\isasymA}{\isasymL}{\isasymU}{\isasymE}{\isacharunderscore}{\kern0pt}at{\isacharunderscore}{\kern0pt}pre\ {\isacharcolon}{\kern0pt}{\isacharcolon}{\kern0pt}\ {\isachardoublequoteopen}NumericParameter\ {\isasymRightarrow}\ Real{\isachardoublequoteclose}\isanewline}%
\SNIP{definition:dotNumericParameter------at-pre-1}{%
\ \ \ \ \ \ \ \ \ \ \ \ \ \ {\isacharparenleft}{\kern0pt}{\isachardoublequoteopen}{\isacharparenleft}{\kern0pt}{\isadigit{1}}{\isacharparenleft}{\kern0pt}{\isacharunderscore}{\kern0pt}{\isacharparenright}{\kern0pt}{\isachardot}{\kern0pt}value\isactrlsub N\isactrlsub u\isactrlsub m\isactrlsub e\isactrlsub r\isactrlsub i\isactrlsub c\isactrlsub P\isactrlsub a\isactrlsub r\isactrlsub a\isactrlsub m\isactrlsub e\isactrlsub t\isactrlsub e\isactrlsub r{\isacharat}{\kern0pt}pre{\isacharparenright}{\kern0pt}{\isachardoublequoteclose}\ {\isadigit{5}}{\isadigit{0}}{\isacharparenright}{\kern0pt}\ \isakeywordTWO{where}\isanewline}%
\SNIP{definition:dotNumericParameter------at-pre-2}{%
\ \ {\isachardoublequoteopen}{\isacharparenleft}{\kern0pt}X{\isacharparenright}{\kern0pt}{\isachardot}{\kern0pt}value\isactrlsub N\isactrlsub u\isactrlsub m\isactrlsub e\isactrlsub r\isactrlsub i\isactrlsub c\isactrlsub P\isactrlsub a\isactrlsub r\isactrlsub a\isactrlsub m\isactrlsub e\isactrlsub t\isactrlsub e\isactrlsub r{\isacharat}{\kern0pt}pre\ {\isasymequiv}\ eval{\isacharunderscore}{\kern0pt}extract\ X\isanewline}%
\SNIP{definition:dotNumericParameter------at-pre-3}{%
\ \ \ \ \ \ \ \ \ \ \ \ \ \ \ \ \ \ \ \ \ \ \ \ {\isacharparenleft}{\kern0pt}deref{\isacharunderscore}{\kern0pt}oid\isactrlsub N\isactrlsub u\isactrlsub m\isactrlsub e\isactrlsub r\isactrlsub i\isactrlsub c\isactrlsub P\isactrlsub a\isactrlsub r\isactrlsub a\isactrlsub m\isactrlsub e\isactrlsub t\isactrlsub e\isactrlsub r\ pre\isactrlsub s\isactrlsub t\isactrlsub a\isactrlsub t\isactrlsub e\isanewline}%
\SNIP{definition:dotNumericParameter------at-pre-4}{%
\ \ \ \ \ \ \ \ \ \ \ \ \ \ \ \ \ \ \ \ \ \ \ \ \ \ {\isacharparenleft}{\kern0pt}select\isactrlsub N\isactrlsub u\isactrlsub m\isactrlsub e\isactrlsub r\isactrlsub i\isactrlsub c\isactrlsub P\isactrlsub a\isactrlsub r\isactrlsub a\isactrlsub m\isactrlsub e\isactrlsub t\isactrlsub e\isactrlsub r{\isasymV}{\isasymA}{\isasymL}{\isasymU}{\isasymE}\ reconst\isactrlsub {\isasymT}\isactrlsub {\isacharunderscore}{\kern0pt}\isactrlsub b\isactrlsub a\isactrlsub s\isactrlsub e{\isacharparenright}{\kern0pt}{\isacharparenright}{\kern0pt}{\isachardoublequoteclose}}%
\SNIP{definition:dotNumericParameter-----at-pre-0}{%
\setisabellecontext{Brake{\isacharunderscore}{\kern0pt}System}%
\isakeywordONE{definition}\isamarkupfalse%
\ dot\isactrlsub N\isactrlsub u\isactrlsub m\isactrlsub e\isactrlsub r\isactrlsub i\isactrlsub c\isactrlsub P\isactrlsub a\isactrlsub r\isactrlsub a\isactrlsub m\isactrlsub e\isactrlsub t\isactrlsub e\isactrlsub r{\isasymU}{\isasymN}{\isasymI}{\isasymT}{\isacharunderscore}{\kern0pt}at{\isacharunderscore}{\kern0pt}pre\ {\isacharcolon}{\kern0pt}{\isacharcolon}{\kern0pt}\ {\isachardoublequoteopen}NumericParameter\ {\isasymRightarrow}\ String{\isachardoublequoteclose}\isanewline}%
\SNIP{definition:dotNumericParameter-----at-pre-1}{%
\ \ \ \ \ \ \ \ \ \ \ \ \ \ {\isacharparenleft}{\kern0pt}{\isachardoublequoteopen}{\isacharparenleft}{\kern0pt}{\isadigit{1}}{\isacharparenleft}{\kern0pt}{\isacharunderscore}{\kern0pt}{\isacharparenright}{\kern0pt}{\isachardot}{\kern0pt}unit\isactrlsub N\isactrlsub u\isactrlsub m\isactrlsub e\isactrlsub r\isactrlsub i\isactrlsub c\isactrlsub P\isactrlsub a\isactrlsub r\isactrlsub a\isactrlsub m\isactrlsub e\isactrlsub t\isactrlsub e\isactrlsub r{\isacharat}{\kern0pt}pre{\isacharparenright}{\kern0pt}{\isachardoublequoteclose}\ {\isadigit{5}}{\isadigit{0}}{\isacharparenright}{\kern0pt}\ \isakeywordTWO{where}\isanewline}%
\SNIP{definition:dotNumericParameter-----at-pre-2}{%
\ \ {\isachardoublequoteopen}{\isacharparenleft}{\kern0pt}X{\isacharparenright}{\kern0pt}{\isachardot}{\kern0pt}unit\isactrlsub N\isactrlsub u\isactrlsub m\isactrlsub e\isactrlsub r\isactrlsub i\isactrlsub c\isactrlsub P\isactrlsub a\isactrlsub r\isactrlsub a\isactrlsub m\isactrlsub e\isactrlsub t\isactrlsub e\isactrlsub r{\isacharat}{\kern0pt}pre\ {\isasymequiv}\ eval{\isacharunderscore}{\kern0pt}extract\ X\isanewline}%
\SNIP{definition:dotNumericParameter-----at-pre-3}{%
\ \ \ \ \ \ \ \ \ \ \ \ \ \ \ \ \ \ \ \ \ \ \ \ {\isacharparenleft}{\kern0pt}deref{\isacharunderscore}{\kern0pt}oid\isactrlsub N\isactrlsub u\isactrlsub m\isactrlsub e\isactrlsub r\isactrlsub i\isactrlsub c\isactrlsub P\isactrlsub a\isactrlsub r\isactrlsub a\isactrlsub m\isactrlsub e\isactrlsub t\isactrlsub e\isactrlsub r\ pre\isactrlsub s\isactrlsub t\isactrlsub a\isactrlsub t\isactrlsub e\isanewline}%
\SNIP{definition:dotNumericParameter-----at-pre-4}{%
\ \ \ \ \ \ \ \ \ \ \ \ \ \ \ \ \ \ \ \ \ \ \ \ \ \ {\isacharparenleft}{\kern0pt}select\isactrlsub N\isactrlsub u\isactrlsub m\isactrlsub e\isactrlsub r\isactrlsub i\isactrlsub c\isactrlsub P\isactrlsub a\isactrlsub r\isactrlsub a\isactrlsub m\isactrlsub e\isactrlsub t\isactrlsub e\isactrlsub r{\isasymU}{\isasymN}{\isasymI}{\isasymT}\ reconst\isactrlsub {\isasymT}\isactrlsub {\isacharunderscore}{\kern0pt}\isactrlsub b\isactrlsub a\isactrlsub s\isactrlsub e{\isacharparenright}{\kern0pt}{\isacharparenright}{\kern0pt}{\isachardoublequoteclose}}%
\SNIP{definition:dotStringParameter---0}{%
\setisabellecontext{Brake{\isacharunderscore}{\kern0pt}System}%
\isakeywordONE{definition}\isamarkupfalse%
\ dot\isactrlsub S\isactrlsub t\isactrlsub r\isactrlsub i\isactrlsub n\isactrlsub g\isactrlsub P\isactrlsub a\isactrlsub r\isactrlsub a\isactrlsub m\isactrlsub e\isactrlsub t\isactrlsub e\isactrlsub r{\isasymI}{\isasymD}\ {\isacharcolon}{\kern0pt}{\isacharcolon}{\kern0pt}\ {\isachardoublequoteopen}StringParameter\ {\isasymRightarrow}\ String{\isachardoublequoteclose}\isanewline}%
\SNIP{definition:dotStringParameter---1}{%
\ \ \ \ \ \ \ \ \ \ \ \ \ \ {\isacharparenleft}{\kern0pt}{\isachardoublequoteopen}{\isacharparenleft}{\kern0pt}{\isadigit{1}}{\isacharparenleft}{\kern0pt}{\isacharunderscore}{\kern0pt}{\isacharparenright}{\kern0pt}{\isachardot}{\kern0pt}id\isactrlsub S\isactrlsub t\isactrlsub r\isactrlsub i\isactrlsub n\isactrlsub g\isactrlsub P\isactrlsub a\isactrlsub r\isactrlsub a\isactrlsub m\isactrlsub e\isactrlsub t\isactrlsub e\isactrlsub r{\isacharparenright}{\kern0pt}{\isachardoublequoteclose}\ {\isadigit{5}}{\isadigit{0}}{\isacharparenright}{\kern0pt}\ \isakeywordTWO{where}\isanewline}%
\SNIP{definition:dotStringParameter---2}{%
\ \ {\isachardoublequoteopen}{\isacharparenleft}{\kern0pt}X{\isacharparenright}{\kern0pt}{\isachardot}{\kern0pt}id\isactrlsub S\isactrlsub t\isactrlsub r\isactrlsub i\isactrlsub n\isactrlsub g\isactrlsub P\isactrlsub a\isactrlsub r\isactrlsub a\isactrlsub m\isactrlsub e\isactrlsub t\isactrlsub e\isactrlsub r\ {\isasymequiv}\ eval{\isacharunderscore}{\kern0pt}extract\ X\isanewline}%
\SNIP{definition:dotStringParameter---3}{%
\ \ \ \ \ \ \ \ \ \ \ \ \ \ \ \ \ \ \ \ \ \ \ \ {\isacharparenleft}{\kern0pt}deref{\isacharunderscore}{\kern0pt}oid\isactrlsub S\isactrlsub t\isactrlsub r\isactrlsub i\isactrlsub n\isactrlsub g\isactrlsub P\isactrlsub a\isactrlsub r\isactrlsub a\isactrlsub m\isactrlsub e\isactrlsub t\isactrlsub e\isactrlsub r\ post\isactrlsub s\isactrlsub t\isactrlsub a\isactrlsub t\isactrlsub e\isanewline}%
\SNIP{definition:dotStringParameter---4}{%
\ \ \ \ \ \ \ \ \ \ \ \ \ \ \ \ \ \ \ \ \ \ \ \ \ \ {\isacharparenleft}{\kern0pt}select\isactrlsub S\isactrlsub t\isactrlsub r\isactrlsub i\isactrlsub n\isactrlsub g\isactrlsub P\isactrlsub a\isactrlsub r\isactrlsub a\isactrlsub m\isactrlsub e\isactrlsub t\isactrlsub e\isactrlsub r{\isasymI}{\isasymD}\ reconst\isactrlsub {\isasymT}\isactrlsub {\isacharunderscore}{\kern0pt}\isactrlsub b\isactrlsub a\isactrlsub s\isactrlsub e{\isacharparenright}{\kern0pt}{\isacharparenright}{\kern0pt}{\isachardoublequoteclose}}%
\SNIP{definition:dotStringParameter-----0}{%
\setisabellecontext{Brake{\isacharunderscore}{\kern0pt}System}%
\isakeywordONE{definition}\isamarkupfalse%
\ dot\isactrlsub S\isactrlsub t\isactrlsub r\isactrlsub i\isactrlsub n\isactrlsub g\isactrlsub P\isactrlsub a\isactrlsub r\isactrlsub a\isactrlsub m\isactrlsub e\isactrlsub t\isactrlsub e\isactrlsub r{\isasymN}{\isasymA}{\isasymM}{\isasymE}\ {\isacharcolon}{\kern0pt}{\isacharcolon}{\kern0pt}\ {\isachardoublequoteopen}StringParameter\ {\isasymRightarrow}\ String{\isachardoublequoteclose}\isanewline}%
\SNIP{definition:dotStringParameter-----1}{%
\ \ \ \ \ \ \ \ \ \ \ \ \ \ {\isacharparenleft}{\kern0pt}{\isachardoublequoteopen}{\isacharparenleft}{\kern0pt}{\isadigit{1}}{\isacharparenleft}{\kern0pt}{\isacharunderscore}{\kern0pt}{\isacharparenright}{\kern0pt}{\isachardot}{\kern0pt}name\isactrlsub S\isactrlsub t\isactrlsub r\isactrlsub i\isactrlsub n\isactrlsub g\isactrlsub P\isactrlsub a\isactrlsub r\isactrlsub a\isactrlsub m\isactrlsub e\isactrlsub t\isactrlsub e\isactrlsub r{\isacharparenright}{\kern0pt}{\isachardoublequoteclose}\ {\isadigit{5}}{\isadigit{0}}{\isacharparenright}{\kern0pt}\ \isakeywordTWO{where}\isanewline}%
\SNIP{definition:dotStringParameter-----2}{%
\ \ {\isachardoublequoteopen}{\isacharparenleft}{\kern0pt}X{\isacharparenright}{\kern0pt}{\isachardot}{\kern0pt}name\isactrlsub S\isactrlsub t\isactrlsub r\isactrlsub i\isactrlsub n\isactrlsub g\isactrlsub P\isactrlsub a\isactrlsub r\isactrlsub a\isactrlsub m\isactrlsub e\isactrlsub t\isactrlsub e\isactrlsub r\ {\isasymequiv}\ eval{\isacharunderscore}{\kern0pt}extract\ X\isanewline}%
\SNIP{definition:dotStringParameter-----3}{%
\ \ \ \ \ \ \ \ \ \ \ \ \ \ \ \ \ \ \ \ \ \ \ \ {\isacharparenleft}{\kern0pt}deref{\isacharunderscore}{\kern0pt}oid\isactrlsub S\isactrlsub t\isactrlsub r\isactrlsub i\isactrlsub n\isactrlsub g\isactrlsub P\isactrlsub a\isactrlsub r\isactrlsub a\isactrlsub m\isactrlsub e\isactrlsub t\isactrlsub e\isactrlsub r\ post\isactrlsub s\isactrlsub t\isactrlsub a\isactrlsub t\isactrlsub e\isanewline}%
\SNIP{definition:dotStringParameter-----4}{%
\ \ \ \ \ \ \ \ \ \ \ \ \ \ \ \ \ \ \ \ \ \ \ \ \ \ {\isacharparenleft}{\kern0pt}select\isactrlsub S\isactrlsub t\isactrlsub r\isactrlsub i\isactrlsub n\isactrlsub g\isactrlsub P\isactrlsub a\isactrlsub r\isactrlsub a\isactrlsub m\isactrlsub e\isactrlsub t\isactrlsub e\isactrlsub r{\isasymN}{\isasymA}{\isasymM}{\isasymE}\ reconst\isactrlsub {\isasymT}\isactrlsub {\isacharunderscore}{\kern0pt}\isactrlsub b\isactrlsub a\isactrlsub s\isactrlsub e{\isacharparenright}{\kern0pt}{\isacharparenright}{\kern0pt}{\isachardoublequoteclose}}%
\SNIP{definition:dotStringParameter------------0}{%
\setisabellecontext{Brake{\isacharunderscore}{\kern0pt}System}%
\isakeywordONE{definition}\isamarkupfalse%
\ dot\isactrlsub S\isactrlsub t\isactrlsub r\isactrlsub i\isactrlsub n\isactrlsub g\isactrlsub P\isactrlsub a\isactrlsub r\isactrlsub a\isactrlsub m\isactrlsub e\isactrlsub t\isactrlsub e\isactrlsub r{\isasymD}{\isasymE}{\isasymS}{\isasymC}{\isasymR}{\isasymI}{\isasymP}{\isasymT}{\isasymI}{\isasymO}{\isasymN}\ {\isacharcolon}{\kern0pt}{\isacharcolon}{\kern0pt}\ {\isachardoublequoteopen}StringParameter\ {\isasymRightarrow}\ String{\isachardoublequoteclose}\isanewline}%
\SNIP{definition:dotStringParameter------------1}{%
\ \ \ \ \ \ \ \ \ \ \ \ \ \ {\isacharparenleft}{\kern0pt}{\isachardoublequoteopen}{\isacharparenleft}{\kern0pt}{\isadigit{1}}{\isacharparenleft}{\kern0pt}{\isacharunderscore}{\kern0pt}{\isacharparenright}{\kern0pt}{\isachardot}{\kern0pt}description\isactrlsub S\isactrlsub t\isactrlsub r\isactrlsub i\isactrlsub n\isactrlsub g\isactrlsub P\isactrlsub a\isactrlsub r\isactrlsub a\isactrlsub m\isactrlsub e\isactrlsub t\isactrlsub e\isactrlsub r{\isacharparenright}{\kern0pt}{\isachardoublequoteclose}\ {\isadigit{5}}{\isadigit{0}}{\isacharparenright}{\kern0pt}\ \isakeywordTWO{where}\isanewline}%
\SNIP{definition:dotStringParameter------------2}{%
\ \ {\isachardoublequoteopen}{\isacharparenleft}{\kern0pt}X{\isacharparenright}{\kern0pt}{\isachardot}{\kern0pt}description\isactrlsub S\isactrlsub t\isactrlsub r\isactrlsub i\isactrlsub n\isactrlsub g\isactrlsub P\isactrlsub a\isactrlsub r\isactrlsub a\isactrlsub m\isactrlsub e\isactrlsub t\isactrlsub e\isactrlsub r\ {\isasymequiv}\ eval{\isacharunderscore}{\kern0pt}extract\ X\isanewline}%
\SNIP{definition:dotStringParameter------------3}{%
\ \ \ \ \ \ \ \ \ \ \ \ \ \ \ \ \ \ \ \ \ \ \ \ {\isacharparenleft}{\kern0pt}deref{\isacharunderscore}{\kern0pt}oid\isactrlsub S\isactrlsub t\isactrlsub r\isactrlsub i\isactrlsub n\isactrlsub g\isactrlsub P\isactrlsub a\isactrlsub r\isactrlsub a\isactrlsub m\isactrlsub e\isactrlsub t\isactrlsub e\isactrlsub r\ post\isactrlsub s\isactrlsub t\isactrlsub a\isactrlsub t\isactrlsub e\isanewline}%
\SNIP{definition:dotStringParameter------------4}{%
\ \ \ \ \ \ \ \ \ \ \ \ \ \ \ \ \ \ \ \ \ \ \ \ \ \ {\isacharparenleft}{\kern0pt}select\isactrlsub S\isactrlsub t\isactrlsub r\isactrlsub i\isactrlsub n\isactrlsub g\isactrlsub P\isactrlsub a\isactrlsub r\isactrlsub a\isactrlsub m\isactrlsub e\isactrlsub t\isactrlsub e\isactrlsub r{\isasymD}{\isasymE}{\isasymS}{\isasymC}{\isasymR}{\isasymI}{\isasymP}{\isasymT}{\isasymI}{\isasymO}{\isasymN}\ reconst\isactrlsub {\isasymT}\isactrlsub {\isacharunderscore}{\kern0pt}\isactrlsub b\isactrlsub a\isactrlsub s\isactrlsub e{\isacharparenright}{\kern0pt}{\isacharparenright}{\kern0pt}{\isachardoublequoteclose}}%
\SNIP{definition:dotStringParameter------0}{%
\setisabellecontext{Brake{\isacharunderscore}{\kern0pt}System}%
\isakeywordONE{definition}\isamarkupfalse%
\ dot\isactrlsub S\isactrlsub t\isactrlsub r\isactrlsub i\isactrlsub n\isactrlsub g\isactrlsub P\isactrlsub a\isactrlsub r\isactrlsub a\isactrlsub m\isactrlsub e\isactrlsub t\isactrlsub e\isactrlsub r{\isasymV}{\isasymA}{\isasymL}{\isasymU}{\isasymE}\ {\isacharcolon}{\kern0pt}{\isacharcolon}{\kern0pt}\ {\isachardoublequoteopen}StringParameter\ {\isasymRightarrow}\ String{\isachardoublequoteclose}\isanewline}%
\SNIP{definition:dotStringParameter------1}{%
\ \ \ \ \ \ \ \ \ \ \ \ \ \ {\isacharparenleft}{\kern0pt}{\isachardoublequoteopen}{\isacharparenleft}{\kern0pt}{\isadigit{1}}{\isacharparenleft}{\kern0pt}{\isacharunderscore}{\kern0pt}{\isacharparenright}{\kern0pt}{\isachardot}{\kern0pt}value\isactrlsub S\isactrlsub t\isactrlsub r\isactrlsub i\isactrlsub n\isactrlsub g\isactrlsub P\isactrlsub a\isactrlsub r\isactrlsub a\isactrlsub m\isactrlsub e\isactrlsub t\isactrlsub e\isactrlsub r{\isacharparenright}{\kern0pt}{\isachardoublequoteclose}\ {\isadigit{5}}{\isadigit{0}}{\isacharparenright}{\kern0pt}\ \isakeywordTWO{where}\isanewline}%
\SNIP{definition:dotStringParameter------2}{%
\ \ {\isachardoublequoteopen}{\isacharparenleft}{\kern0pt}X{\isacharparenright}{\kern0pt}{\isachardot}{\kern0pt}value\isactrlsub S\isactrlsub t\isactrlsub r\isactrlsub i\isactrlsub n\isactrlsub g\isactrlsub P\isactrlsub a\isactrlsub r\isactrlsub a\isactrlsub m\isactrlsub e\isactrlsub t\isactrlsub e\isactrlsub r\ {\isasymequiv}\ eval{\isacharunderscore}{\kern0pt}extract\ X\isanewline}%
\SNIP{definition:dotStringParameter------3}{%
\ \ \ \ \ \ \ \ \ \ \ \ \ \ \ \ \ \ \ \ \ \ \ \ {\isacharparenleft}{\kern0pt}deref{\isacharunderscore}{\kern0pt}oid\isactrlsub S\isactrlsub t\isactrlsub r\isactrlsub i\isactrlsub n\isactrlsub g\isactrlsub P\isactrlsub a\isactrlsub r\isactrlsub a\isactrlsub m\isactrlsub e\isactrlsub t\isactrlsub e\isactrlsub r\ post\isactrlsub s\isactrlsub t\isactrlsub a\isactrlsub t\isactrlsub e\isanewline}%
\SNIP{definition:dotStringParameter------4}{%
\ \ \ \ \ \ \ \ \ \ \ \ \ \ \ \ \ \ \ \ \ \ \ \ \ \ {\isacharparenleft}{\kern0pt}select\isactrlsub S\isactrlsub t\isactrlsub r\isactrlsub i\isactrlsub n\isactrlsub g\isactrlsub P\isactrlsub a\isactrlsub r\isactrlsub a\isactrlsub m\isactrlsub e\isactrlsub t\isactrlsub e\isactrlsub r{\isasymV}{\isasymA}{\isasymL}{\isasymU}{\isasymE}\ reconst\isactrlsub {\isasymT}\isactrlsub {\isacharunderscore}{\kern0pt}\isactrlsub b\isactrlsub a\isactrlsub s\isactrlsub e{\isacharparenright}{\kern0pt}{\isacharparenright}{\kern0pt}{\isachardoublequoteclose}}%
\SNIP{definition:dotStringParameter-----0}{%
\setisabellecontext{Brake{\isacharunderscore}{\kern0pt}System}%
\isakeywordONE{definition}\isamarkupfalse%
\ dot\isactrlsub S\isactrlsub t\isactrlsub r\isactrlsub i\isactrlsub n\isactrlsub g\isactrlsub P\isactrlsub a\isactrlsub r\isactrlsub a\isactrlsub m\isactrlsub e\isactrlsub t\isactrlsub e\isactrlsub r{\isasymU}{\isasymN}{\isasymI}{\isasymT}\ {\isacharcolon}{\kern0pt}{\isacharcolon}{\kern0pt}\ {\isachardoublequoteopen}StringParameter\ {\isasymRightarrow}\ String{\isachardoublequoteclose}\isanewline}%
\SNIP{definition:dotStringParameter-----1}{%
\ \ \ \ \ \ \ \ \ \ \ \ \ \ {\isacharparenleft}{\kern0pt}{\isachardoublequoteopen}{\isacharparenleft}{\kern0pt}{\isadigit{1}}{\isacharparenleft}{\kern0pt}{\isacharunderscore}{\kern0pt}{\isacharparenright}{\kern0pt}{\isachardot}{\kern0pt}unit\isactrlsub S\isactrlsub t\isactrlsub r\isactrlsub i\isactrlsub n\isactrlsub g\isactrlsub P\isactrlsub a\isactrlsub r\isactrlsub a\isactrlsub m\isactrlsub e\isactrlsub t\isactrlsub e\isactrlsub r{\isacharparenright}{\kern0pt}{\isachardoublequoteclose}\ {\isadigit{5}}{\isadigit{0}}{\isacharparenright}{\kern0pt}\ \isakeywordTWO{where}\isanewline}%
\SNIP{definition:dotStringParameter-----2}{%
\ \ {\isachardoublequoteopen}{\isacharparenleft}{\kern0pt}X{\isacharparenright}{\kern0pt}{\isachardot}{\kern0pt}unit\isactrlsub S\isactrlsub t\isactrlsub r\isactrlsub i\isactrlsub n\isactrlsub g\isactrlsub P\isactrlsub a\isactrlsub r\isactrlsub a\isactrlsub m\isactrlsub e\isactrlsub t\isactrlsub e\isactrlsub r\ {\isasymequiv}\ eval{\isacharunderscore}{\kern0pt}extract\ X\isanewline}%
\SNIP{definition:dotStringParameter-----3}{%
\ \ \ \ \ \ \ \ \ \ \ \ \ \ \ \ \ \ \ \ \ \ \ \ {\isacharparenleft}{\kern0pt}deref{\isacharunderscore}{\kern0pt}oid\isactrlsub S\isactrlsub t\isactrlsub r\isactrlsub i\isactrlsub n\isactrlsub g\isactrlsub P\isactrlsub a\isactrlsub r\isactrlsub a\isactrlsub m\isactrlsub e\isactrlsub t\isactrlsub e\isactrlsub r\ post\isactrlsub s\isactrlsub t\isactrlsub a\isactrlsub t\isactrlsub e\isanewline}%
\SNIP{definition:dotStringParameter-----4}{%
\ \ \ \ \ \ \ \ \ \ \ \ \ \ \ \ \ \ \ \ \ \ \ \ \ \ {\isacharparenleft}{\kern0pt}select\isactrlsub S\isactrlsub t\isactrlsub r\isactrlsub i\isactrlsub n\isactrlsub g\isactrlsub P\isactrlsub a\isactrlsub r\isactrlsub a\isactrlsub m\isactrlsub e\isactrlsub t\isactrlsub e\isactrlsub r{\isasymU}{\isasymN}{\isasymI}{\isasymT}\ reconst\isactrlsub {\isasymT}\isactrlsub {\isacharunderscore}{\kern0pt}\isactrlsub b\isactrlsub a\isactrlsub s\isactrlsub e{\isacharparenright}{\kern0pt}{\isacharparenright}{\kern0pt}{\isachardoublequoteclose}}%
\SNIP{definition:dotStringParameter---at-pre-0}{%
\setisabellecontext{Brake{\isacharunderscore}{\kern0pt}System}%
\isakeywordONE{definition}\isamarkupfalse%
\ dot\isactrlsub S\isactrlsub t\isactrlsub r\isactrlsub i\isactrlsub n\isactrlsub g\isactrlsub P\isactrlsub a\isactrlsub r\isactrlsub a\isactrlsub m\isactrlsub e\isactrlsub t\isactrlsub e\isactrlsub r{\isasymI}{\isasymD}{\isacharunderscore}{\kern0pt}at{\isacharunderscore}{\kern0pt}pre\ {\isacharcolon}{\kern0pt}{\isacharcolon}{\kern0pt}\ {\isachardoublequoteopen}StringParameter\ {\isasymRightarrow}\ String{\isachardoublequoteclose}\isanewline}%
\SNIP{definition:dotStringParameter---at-pre-1}{%
\ \ \ \ \ \ \ \ \ \ \ \ \ \ {\isacharparenleft}{\kern0pt}{\isachardoublequoteopen}{\isacharparenleft}{\kern0pt}{\isadigit{1}}{\isacharparenleft}{\kern0pt}{\isacharunderscore}{\kern0pt}{\isacharparenright}{\kern0pt}{\isachardot}{\kern0pt}id\isactrlsub S\isactrlsub t\isactrlsub r\isactrlsub i\isactrlsub n\isactrlsub g\isactrlsub P\isactrlsub a\isactrlsub r\isactrlsub a\isactrlsub m\isactrlsub e\isactrlsub t\isactrlsub e\isactrlsub r{\isacharat}{\kern0pt}pre{\isacharparenright}{\kern0pt}{\isachardoublequoteclose}\ {\isadigit{5}}{\isadigit{0}}{\isacharparenright}{\kern0pt}\ \isakeywordTWO{where}\isanewline}%
\SNIP{definition:dotStringParameter---at-pre-2}{%
\ \ {\isachardoublequoteopen}{\isacharparenleft}{\kern0pt}X{\isacharparenright}{\kern0pt}{\isachardot}{\kern0pt}id\isactrlsub S\isactrlsub t\isactrlsub r\isactrlsub i\isactrlsub n\isactrlsub g\isactrlsub P\isactrlsub a\isactrlsub r\isactrlsub a\isactrlsub m\isactrlsub e\isactrlsub t\isactrlsub e\isactrlsub r{\isacharat}{\kern0pt}pre\ {\isasymequiv}\ eval{\isacharunderscore}{\kern0pt}extract\ X\isanewline}%
\SNIP{definition:dotStringParameter---at-pre-3}{%
\ \ \ \ \ \ \ \ \ \ \ \ \ \ \ \ \ \ \ \ \ \ \ \ {\isacharparenleft}{\kern0pt}deref{\isacharunderscore}{\kern0pt}oid\isactrlsub S\isactrlsub t\isactrlsub r\isactrlsub i\isactrlsub n\isactrlsub g\isactrlsub P\isactrlsub a\isactrlsub r\isactrlsub a\isactrlsub m\isactrlsub e\isactrlsub t\isactrlsub e\isactrlsub r\ pre\isactrlsub s\isactrlsub t\isactrlsub a\isactrlsub t\isactrlsub e\isanewline}%
\SNIP{definition:dotStringParameter---at-pre-4}{%
\ \ \ \ \ \ \ \ \ \ \ \ \ \ \ \ \ \ \ \ \ \ \ \ \ \ {\isacharparenleft}{\kern0pt}select\isactrlsub S\isactrlsub t\isactrlsub r\isactrlsub i\isactrlsub n\isactrlsub g\isactrlsub P\isactrlsub a\isactrlsub r\isactrlsub a\isactrlsub m\isactrlsub e\isactrlsub t\isactrlsub e\isactrlsub r{\isasymI}{\isasymD}\ reconst\isactrlsub {\isasymT}\isactrlsub {\isacharunderscore}{\kern0pt}\isactrlsub b\isactrlsub a\isactrlsub s\isactrlsub e{\isacharparenright}{\kern0pt}{\isacharparenright}{\kern0pt}{\isachardoublequoteclose}}%
\SNIP{definition:dotStringParameter-----at-pre-0}{%
\setisabellecontext{Brake{\isacharunderscore}{\kern0pt}System}%
\isakeywordONE{definition}\isamarkupfalse%
\ dot\isactrlsub S\isactrlsub t\isactrlsub r\isactrlsub i\isactrlsub n\isactrlsub g\isactrlsub P\isactrlsub a\isactrlsub r\isactrlsub a\isactrlsub m\isactrlsub e\isactrlsub t\isactrlsub e\isactrlsub r{\isasymN}{\isasymA}{\isasymM}{\isasymE}{\isacharunderscore}{\kern0pt}at{\isacharunderscore}{\kern0pt}pre\ {\isacharcolon}{\kern0pt}{\isacharcolon}{\kern0pt}\ {\isachardoublequoteopen}StringParameter\ {\isasymRightarrow}\ String{\isachardoublequoteclose}\isanewline}%
\SNIP{definition:dotStringParameter-----at-pre-1}{%
\ \ \ \ \ \ \ \ \ \ \ \ \ \ {\isacharparenleft}{\kern0pt}{\isachardoublequoteopen}{\isacharparenleft}{\kern0pt}{\isadigit{1}}{\isacharparenleft}{\kern0pt}{\isacharunderscore}{\kern0pt}{\isacharparenright}{\kern0pt}{\isachardot}{\kern0pt}name\isactrlsub S\isactrlsub t\isactrlsub r\isactrlsub i\isactrlsub n\isactrlsub g\isactrlsub P\isactrlsub a\isactrlsub r\isactrlsub a\isactrlsub m\isactrlsub e\isactrlsub t\isactrlsub e\isactrlsub r{\isacharat}{\kern0pt}pre{\isacharparenright}{\kern0pt}{\isachardoublequoteclose}\ {\isadigit{5}}{\isadigit{0}}{\isacharparenright}{\kern0pt}\ \isakeywordTWO{where}\isanewline}%
\SNIP{definition:dotStringParameter-----at-pre-2}{%
\ \ {\isachardoublequoteopen}{\isacharparenleft}{\kern0pt}X{\isacharparenright}{\kern0pt}{\isachardot}{\kern0pt}name\isactrlsub S\isactrlsub t\isactrlsub r\isactrlsub i\isactrlsub n\isactrlsub g\isactrlsub P\isactrlsub a\isactrlsub r\isactrlsub a\isactrlsub m\isactrlsub e\isactrlsub t\isactrlsub e\isactrlsub r{\isacharat}{\kern0pt}pre\ {\isasymequiv}\ eval{\isacharunderscore}{\kern0pt}extract\ X\isanewline}%
\SNIP{definition:dotStringParameter-----at-pre-3}{%
\ \ \ \ \ \ \ \ \ \ \ \ \ \ \ \ \ \ \ \ \ \ \ \ {\isacharparenleft}{\kern0pt}deref{\isacharunderscore}{\kern0pt}oid\isactrlsub S\isactrlsub t\isactrlsub r\isactrlsub i\isactrlsub n\isactrlsub g\isactrlsub P\isactrlsub a\isactrlsub r\isactrlsub a\isactrlsub m\isactrlsub e\isactrlsub t\isactrlsub e\isactrlsub r\ pre\isactrlsub s\isactrlsub t\isactrlsub a\isactrlsub t\isactrlsub e\isanewline}%
\SNIP{definition:dotStringParameter-----at-pre-4}{%
\ \ \ \ \ \ \ \ \ \ \ \ \ \ \ \ \ \ \ \ \ \ \ \ \ \ {\isacharparenleft}{\kern0pt}select\isactrlsub S\isactrlsub t\isactrlsub r\isactrlsub i\isactrlsub n\isactrlsub g\isactrlsub P\isactrlsub a\isactrlsub r\isactrlsub a\isactrlsub m\isactrlsub e\isactrlsub t\isactrlsub e\isactrlsub r{\isasymN}{\isasymA}{\isasymM}{\isasymE}\ reconst\isactrlsub {\isasymT}\isactrlsub {\isacharunderscore}{\kern0pt}\isactrlsub b\isactrlsub a\isactrlsub s\isactrlsub e{\isacharparenright}{\kern0pt}{\isacharparenright}{\kern0pt}{\isachardoublequoteclose}}%
\SNIP{definition:dotStringParameter------------at-pre-0}{%
\setisabellecontext{Brake{\isacharunderscore}{\kern0pt}System}%
\isakeywordONE{definition}\isamarkupfalse%
\ dot\isactrlsub S\isactrlsub t\isactrlsub r\isactrlsub i\isactrlsub n\isactrlsub g\isactrlsub P\isactrlsub a\isactrlsub r\isactrlsub a\isactrlsub m\isactrlsub e\isactrlsub t\isactrlsub e\isactrlsub r{\isasymD}{\isasymE}{\isasymS}{\isasymC}{\isasymR}{\isasymI}{\isasymP}{\isasymT}{\isasymI}{\isasymO}{\isasymN}{\isacharunderscore}{\kern0pt}at{\isacharunderscore}{\kern0pt}pre\ {\isacharcolon}{\kern0pt}{\isacharcolon}{\kern0pt}\ {\isachardoublequoteopen}StringParameter\ {\isasymRightarrow}\ String{\isachardoublequoteclose}\isanewline}%
\SNIP{definition:dotStringParameter------------at-pre-1}{%
\ \ \ \ \ \ \ \ \ \ \ \ \ \ {\isacharparenleft}{\kern0pt}{\isachardoublequoteopen}{\isacharparenleft}{\kern0pt}{\isadigit{1}}{\isacharparenleft}{\kern0pt}{\isacharunderscore}{\kern0pt}{\isacharparenright}{\kern0pt}{\isachardot}{\kern0pt}description\isactrlsub S\isactrlsub t\isactrlsub r\isactrlsub i\isactrlsub n\isactrlsub g\isactrlsub P\isactrlsub a\isactrlsub r\isactrlsub a\isactrlsub m\isactrlsub e\isactrlsub t\isactrlsub e\isactrlsub r{\isacharat}{\kern0pt}pre{\isacharparenright}{\kern0pt}{\isachardoublequoteclose}\ {\isadigit{5}}{\isadigit{0}}{\isacharparenright}{\kern0pt}\ \isakeywordTWO{where}\isanewline}%
\SNIP{definition:dotStringParameter------------at-pre-2}{%
\ \ {\isachardoublequoteopen}{\isacharparenleft}{\kern0pt}X{\isacharparenright}{\kern0pt}{\isachardot}{\kern0pt}description\isactrlsub S\isactrlsub t\isactrlsub r\isactrlsub i\isactrlsub n\isactrlsub g\isactrlsub P\isactrlsub a\isactrlsub r\isactrlsub a\isactrlsub m\isactrlsub e\isactrlsub t\isactrlsub e\isactrlsub r{\isacharat}{\kern0pt}pre\ {\isasymequiv}\ eval{\isacharunderscore}{\kern0pt}extract\ X\isanewline}%
\SNIP{definition:dotStringParameter------------at-pre-3}{%
\ \ \ \ \ \ \ \ \ \ \ \ \ \ \ \ \ \ \ \ \ \ \ \ {\isacharparenleft}{\kern0pt}deref{\isacharunderscore}{\kern0pt}oid\isactrlsub S\isactrlsub t\isactrlsub r\isactrlsub i\isactrlsub n\isactrlsub g\isactrlsub P\isactrlsub a\isactrlsub r\isactrlsub a\isactrlsub m\isactrlsub e\isactrlsub t\isactrlsub e\isactrlsub r\ pre\isactrlsub s\isactrlsub t\isactrlsub a\isactrlsub t\isactrlsub e\isanewline}%
\SNIP{definition:dotStringParameter------------at-pre-4}{%
\ \ \ \ \ \ \ \ \ \ \ \ \ \ \ \ \ \ \ \ \ \ \ \ \ \ {\isacharparenleft}{\kern0pt}select\isactrlsub S\isactrlsub t\isactrlsub r\isactrlsub i\isactrlsub n\isactrlsub g\isactrlsub P\isactrlsub a\isactrlsub r\isactrlsub a\isactrlsub m\isactrlsub e\isactrlsub t\isactrlsub e\isactrlsub r{\isasymD}{\isasymE}{\isasymS}{\isasymC}{\isasymR}{\isasymI}{\isasymP}{\isasymT}{\isasymI}{\isasymO}{\isasymN}\ reconst\isactrlsub {\isasymT}\isactrlsub {\isacharunderscore}{\kern0pt}\isactrlsub b\isactrlsub a\isactrlsub s\isactrlsub e{\isacharparenright}{\kern0pt}{\isacharparenright}{\kern0pt}{\isachardoublequoteclose}}%
\SNIP{definition:dotStringParameter------at-pre-0}{%
\setisabellecontext{Brake{\isacharunderscore}{\kern0pt}System}%
\isakeywordONE{definition}\isamarkupfalse%
\ dot\isactrlsub S\isactrlsub t\isactrlsub r\isactrlsub i\isactrlsub n\isactrlsub g\isactrlsub P\isactrlsub a\isactrlsub r\isactrlsub a\isactrlsub m\isactrlsub e\isactrlsub t\isactrlsub e\isactrlsub r{\isasymV}{\isasymA}{\isasymL}{\isasymU}{\isasymE}{\isacharunderscore}{\kern0pt}at{\isacharunderscore}{\kern0pt}pre\ {\isacharcolon}{\kern0pt}{\isacharcolon}{\kern0pt}\ {\isachardoublequoteopen}StringParameter\ {\isasymRightarrow}\ String{\isachardoublequoteclose}\isanewline}%
\SNIP{definition:dotStringParameter------at-pre-1}{%
\ \ \ \ \ \ \ \ \ \ \ \ \ \ {\isacharparenleft}{\kern0pt}{\isachardoublequoteopen}{\isacharparenleft}{\kern0pt}{\isadigit{1}}{\isacharparenleft}{\kern0pt}{\isacharunderscore}{\kern0pt}{\isacharparenright}{\kern0pt}{\isachardot}{\kern0pt}value\isactrlsub S\isactrlsub t\isactrlsub r\isactrlsub i\isactrlsub n\isactrlsub g\isactrlsub P\isactrlsub a\isactrlsub r\isactrlsub a\isactrlsub m\isactrlsub e\isactrlsub t\isactrlsub e\isactrlsub r{\isacharat}{\kern0pt}pre{\isacharparenright}{\kern0pt}{\isachardoublequoteclose}\ {\isadigit{5}}{\isadigit{0}}{\isacharparenright}{\kern0pt}\ \isakeywordTWO{where}\isanewline}%
\SNIP{definition:dotStringParameter------at-pre-2}{%
\ \ {\isachardoublequoteopen}{\isacharparenleft}{\kern0pt}X{\isacharparenright}{\kern0pt}{\isachardot}{\kern0pt}value\isactrlsub S\isactrlsub t\isactrlsub r\isactrlsub i\isactrlsub n\isactrlsub g\isactrlsub P\isactrlsub a\isactrlsub r\isactrlsub a\isactrlsub m\isactrlsub e\isactrlsub t\isactrlsub e\isactrlsub r{\isacharat}{\kern0pt}pre\ {\isasymequiv}\ eval{\isacharunderscore}{\kern0pt}extract\ X\isanewline}%
\SNIP{definition:dotStringParameter------at-pre-3}{%
\ \ \ \ \ \ \ \ \ \ \ \ \ \ \ \ \ \ \ \ \ \ \ \ {\isacharparenleft}{\kern0pt}deref{\isacharunderscore}{\kern0pt}oid\isactrlsub S\isactrlsub t\isactrlsub r\isactrlsub i\isactrlsub n\isactrlsub g\isactrlsub P\isactrlsub a\isactrlsub r\isactrlsub a\isactrlsub m\isactrlsub e\isactrlsub t\isactrlsub e\isactrlsub r\ pre\isactrlsub s\isactrlsub t\isactrlsub a\isactrlsub t\isactrlsub e\isanewline}%
\SNIP{definition:dotStringParameter------at-pre-4}{%
\ \ \ \ \ \ \ \ \ \ \ \ \ \ \ \ \ \ \ \ \ \ \ \ \ \ {\isacharparenleft}{\kern0pt}select\isactrlsub S\isactrlsub t\isactrlsub r\isactrlsub i\isactrlsub n\isactrlsub g\isactrlsub P\isactrlsub a\isactrlsub r\isactrlsub a\isactrlsub m\isactrlsub e\isactrlsub t\isactrlsub e\isactrlsub r{\isasymV}{\isasymA}{\isasymL}{\isasymU}{\isasymE}\ reconst\isactrlsub {\isasymT}\isactrlsub {\isacharunderscore}{\kern0pt}\isactrlsub b\isactrlsub a\isactrlsub s\isactrlsub e{\isacharparenright}{\kern0pt}{\isacharparenright}{\kern0pt}{\isachardoublequoteclose}}%
\SNIP{definition:dotStringParameter-----at-pre-0}{%
\setisabellecontext{Brake{\isacharunderscore}{\kern0pt}System}%
\isakeywordONE{definition}\isamarkupfalse%
\ dot\isactrlsub S\isactrlsub t\isactrlsub r\isactrlsub i\isactrlsub n\isactrlsub g\isactrlsub P\isactrlsub a\isactrlsub r\isactrlsub a\isactrlsub m\isactrlsub e\isactrlsub t\isactrlsub e\isactrlsub r{\isasymU}{\isasymN}{\isasymI}{\isasymT}{\isacharunderscore}{\kern0pt}at{\isacharunderscore}{\kern0pt}pre\ {\isacharcolon}{\kern0pt}{\isacharcolon}{\kern0pt}\ {\isachardoublequoteopen}StringParameter\ {\isasymRightarrow}\ String{\isachardoublequoteclose}\isanewline}%
\SNIP{definition:dotStringParameter-----at-pre-1}{%
\ \ \ \ \ \ \ \ \ \ \ \ \ \ {\isacharparenleft}{\kern0pt}{\isachardoublequoteopen}{\isacharparenleft}{\kern0pt}{\isadigit{1}}{\isacharparenleft}{\kern0pt}{\isacharunderscore}{\kern0pt}{\isacharparenright}{\kern0pt}{\isachardot}{\kern0pt}unit\isactrlsub S\isactrlsub t\isactrlsub r\isactrlsub i\isactrlsub n\isactrlsub g\isactrlsub P\isactrlsub a\isactrlsub r\isactrlsub a\isactrlsub m\isactrlsub e\isactrlsub t\isactrlsub e\isactrlsub r{\isacharat}{\kern0pt}pre{\isacharparenright}{\kern0pt}{\isachardoublequoteclose}\ {\isadigit{5}}{\isadigit{0}}{\isacharparenright}{\kern0pt}\ \isakeywordTWO{where}\isanewline}%
\SNIP{definition:dotStringParameter-----at-pre-2}{%
\ \ {\isachardoublequoteopen}{\isacharparenleft}{\kern0pt}X{\isacharparenright}{\kern0pt}{\isachardot}{\kern0pt}unit\isactrlsub S\isactrlsub t\isactrlsub r\isactrlsub i\isactrlsub n\isactrlsub g\isactrlsub P\isactrlsub a\isactrlsub r\isactrlsub a\isactrlsub m\isactrlsub e\isactrlsub t\isactrlsub e\isactrlsub r{\isacharat}{\kern0pt}pre\ {\isasymequiv}\ eval{\isacharunderscore}{\kern0pt}extract\ X\isanewline}%
\SNIP{definition:dotStringParameter-----at-pre-3}{%
\ \ \ \ \ \ \ \ \ \ \ \ \ \ \ \ \ \ \ \ \ \ \ \ {\isacharparenleft}{\kern0pt}deref{\isacharunderscore}{\kern0pt}oid\isactrlsub S\isactrlsub t\isactrlsub r\isactrlsub i\isactrlsub n\isactrlsub g\isactrlsub P\isactrlsub a\isactrlsub r\isactrlsub a\isactrlsub m\isactrlsub e\isactrlsub t\isactrlsub e\isactrlsub r\ pre\isactrlsub s\isactrlsub t\isactrlsub a\isactrlsub t\isactrlsub e\isanewline}%
\SNIP{definition:dotStringParameter-----at-pre-4}{%
\ \ \ \ \ \ \ \ \ \ \ \ \ \ \ \ \ \ \ \ \ \ \ \ \ \ {\isacharparenleft}{\kern0pt}select\isactrlsub S\isactrlsub t\isactrlsub r\isactrlsub i\isactrlsub n\isactrlsub g\isactrlsub P\isactrlsub a\isactrlsub r\isactrlsub a\isactrlsub m\isactrlsub e\isactrlsub t\isactrlsub e\isactrlsub r{\isasymU}{\isasymN}{\isasymI}{\isasymT}\ reconst\isactrlsub {\isasymT}\isactrlsub {\isacharunderscore}{\kern0pt}\isactrlsub b\isactrlsub a\isactrlsub s\isactrlsub e{\isacharparenright}{\kern0pt}{\isacharparenright}{\kern0pt}{\isachardoublequoteclose}}%
\SNIP{definition:dotBooleanParameter---0}{%
\setisabellecontext{Brake{\isacharunderscore}{\kern0pt}System}%
\isakeywordONE{definition}\isamarkupfalse%
\ dot\isactrlsub B\isactrlsub o\isactrlsub o\isactrlsub l\isactrlsub e\isactrlsub a\isactrlsub n\isactrlsub P\isactrlsub a\isactrlsub r\isactrlsub a\isactrlsub m\isactrlsub e\isactrlsub t\isactrlsub e\isactrlsub r{\isasymI}{\isasymD}\ {\isacharcolon}{\kern0pt}{\isacharcolon}{\kern0pt}\ {\isachardoublequoteopen}BooleanParameter\ {\isasymRightarrow}\ String{\isachardoublequoteclose}\isanewline}%
\SNIP{definition:dotBooleanParameter---1}{%
\ \ \ \ \ \ \ \ \ \ \ \ \ \ {\isacharparenleft}{\kern0pt}{\isachardoublequoteopen}{\isacharparenleft}{\kern0pt}{\isadigit{1}}{\isacharparenleft}{\kern0pt}{\isacharunderscore}{\kern0pt}{\isacharparenright}{\kern0pt}{\isachardot}{\kern0pt}id\isactrlsub B\isactrlsub o\isactrlsub o\isactrlsub l\isactrlsub e\isactrlsub a\isactrlsub n\isactrlsub P\isactrlsub a\isactrlsub r\isactrlsub a\isactrlsub m\isactrlsub e\isactrlsub t\isactrlsub e\isactrlsub r{\isacharparenright}{\kern0pt}{\isachardoublequoteclose}\ {\isadigit{5}}{\isadigit{0}}{\isacharparenright}{\kern0pt}\ \isakeywordTWO{where}\isanewline}%
\SNIP{definition:dotBooleanParameter---2}{%
\ \ {\isachardoublequoteopen}{\isacharparenleft}{\kern0pt}X{\isacharparenright}{\kern0pt}{\isachardot}{\kern0pt}id\isactrlsub B\isactrlsub o\isactrlsub o\isactrlsub l\isactrlsub e\isactrlsub a\isactrlsub n\isactrlsub P\isactrlsub a\isactrlsub r\isactrlsub a\isactrlsub m\isactrlsub e\isactrlsub t\isactrlsub e\isactrlsub r\ {\isasymequiv}\ eval{\isacharunderscore}{\kern0pt}extract\ X\isanewline}%
\SNIP{definition:dotBooleanParameter---3}{%
\ \ \ \ \ \ \ \ \ \ \ \ \ \ \ \ \ \ \ \ \ \ \ \ {\isacharparenleft}{\kern0pt}deref{\isacharunderscore}{\kern0pt}oid\isactrlsub B\isactrlsub o\isactrlsub o\isactrlsub l\isactrlsub e\isactrlsub a\isactrlsub n\isactrlsub P\isactrlsub a\isactrlsub r\isactrlsub a\isactrlsub m\isactrlsub e\isactrlsub t\isactrlsub e\isactrlsub r\ post\isactrlsub s\isactrlsub t\isactrlsub a\isactrlsub t\isactrlsub e\isanewline}%
\SNIP{definition:dotBooleanParameter---4}{%
\ \ \ \ \ \ \ \ \ \ \ \ \ \ \ \ \ \ \ \ \ \ \ \ \ \ {\isacharparenleft}{\kern0pt}select\isactrlsub B\isactrlsub o\isactrlsub o\isactrlsub l\isactrlsub e\isactrlsub a\isactrlsub n\isactrlsub P\isactrlsub a\isactrlsub r\isactrlsub a\isactrlsub m\isactrlsub e\isactrlsub t\isactrlsub e\isactrlsub r{\isasymI}{\isasymD}\ reconst\isactrlsub {\isasymT}\isactrlsub {\isacharunderscore}{\kern0pt}\isactrlsub b\isactrlsub a\isactrlsub s\isactrlsub e{\isacharparenright}{\kern0pt}{\isacharparenright}{\kern0pt}{\isachardoublequoteclose}}%
\SNIP{definition:dotBooleanParameter-----0}{%
\setisabellecontext{Brake{\isacharunderscore}{\kern0pt}System}%
\isakeywordONE{definition}\isamarkupfalse%
\ dot\isactrlsub B\isactrlsub o\isactrlsub o\isactrlsub l\isactrlsub e\isactrlsub a\isactrlsub n\isactrlsub P\isactrlsub a\isactrlsub r\isactrlsub a\isactrlsub m\isactrlsub e\isactrlsub t\isactrlsub e\isactrlsub r{\isasymN}{\isasymA}{\isasymM}{\isasymE}\ {\isacharcolon}{\kern0pt}{\isacharcolon}{\kern0pt}\ {\isachardoublequoteopen}BooleanParameter\ {\isasymRightarrow}\ String{\isachardoublequoteclose}\isanewline}%
\SNIP{definition:dotBooleanParameter-----1}{%
\ \ \ \ \ \ \ \ \ \ \ \ \ \ {\isacharparenleft}{\kern0pt}{\isachardoublequoteopen}{\isacharparenleft}{\kern0pt}{\isadigit{1}}{\isacharparenleft}{\kern0pt}{\isacharunderscore}{\kern0pt}{\isacharparenright}{\kern0pt}{\isachardot}{\kern0pt}name\isactrlsub B\isactrlsub o\isactrlsub o\isactrlsub l\isactrlsub e\isactrlsub a\isactrlsub n\isactrlsub P\isactrlsub a\isactrlsub r\isactrlsub a\isactrlsub m\isactrlsub e\isactrlsub t\isactrlsub e\isactrlsub r{\isacharparenright}{\kern0pt}{\isachardoublequoteclose}\ {\isadigit{5}}{\isadigit{0}}{\isacharparenright}{\kern0pt}\ \isakeywordTWO{where}\isanewline}%
\SNIP{definition:dotBooleanParameter-----2}{%
\ \ {\isachardoublequoteopen}{\isacharparenleft}{\kern0pt}X{\isacharparenright}{\kern0pt}{\isachardot}{\kern0pt}name\isactrlsub B\isactrlsub o\isactrlsub o\isactrlsub l\isactrlsub e\isactrlsub a\isactrlsub n\isactrlsub P\isactrlsub a\isactrlsub r\isactrlsub a\isactrlsub m\isactrlsub e\isactrlsub t\isactrlsub e\isactrlsub r\ {\isasymequiv}\ eval{\isacharunderscore}{\kern0pt}extract\ X\isanewline}%
\SNIP{definition:dotBooleanParameter-----3}{%
\ \ \ \ \ \ \ \ \ \ \ \ \ \ \ \ \ \ \ \ \ \ \ \ {\isacharparenleft}{\kern0pt}deref{\isacharunderscore}{\kern0pt}oid\isactrlsub B\isactrlsub o\isactrlsub o\isactrlsub l\isactrlsub e\isactrlsub a\isactrlsub n\isactrlsub P\isactrlsub a\isactrlsub r\isactrlsub a\isactrlsub m\isactrlsub e\isactrlsub t\isactrlsub e\isactrlsub r\ post\isactrlsub s\isactrlsub t\isactrlsub a\isactrlsub t\isactrlsub e\isanewline}%
\SNIP{definition:dotBooleanParameter-----4}{%
\ \ \ \ \ \ \ \ \ \ \ \ \ \ \ \ \ \ \ \ \ \ \ \ \ \ {\isacharparenleft}{\kern0pt}select\isactrlsub B\isactrlsub o\isactrlsub o\isactrlsub l\isactrlsub e\isactrlsub a\isactrlsub n\isactrlsub P\isactrlsub a\isactrlsub r\isactrlsub a\isactrlsub m\isactrlsub e\isactrlsub t\isactrlsub e\isactrlsub r{\isasymN}{\isasymA}{\isasymM}{\isasymE}\ reconst\isactrlsub {\isasymT}\isactrlsub {\isacharunderscore}{\kern0pt}\isactrlsub b\isactrlsub a\isactrlsub s\isactrlsub e{\isacharparenright}{\kern0pt}{\isacharparenright}{\kern0pt}{\isachardoublequoteclose}}%
\SNIP{definition:dotBooleanParameter------------0}{%
\setisabellecontext{Brake{\isacharunderscore}{\kern0pt}System}%
\isakeywordONE{definition}\isamarkupfalse%
\ dot\isactrlsub B\isactrlsub o\isactrlsub o\isactrlsub l\isactrlsub e\isactrlsub a\isactrlsub n\isactrlsub P\isactrlsub a\isactrlsub r\isactrlsub a\isactrlsub m\isactrlsub e\isactrlsub t\isactrlsub e\isactrlsub r{\isasymD}{\isasymE}{\isasymS}{\isasymC}{\isasymR}{\isasymI}{\isasymP}{\isasymT}{\isasymI}{\isasymO}{\isasymN}\ {\isacharcolon}{\kern0pt}{\isacharcolon}{\kern0pt}\isanewline}%
\SNIP{definition:dotBooleanParameter------------1}{%
\ \ {\isachardoublequoteopen}BooleanParameter\ {\isasymRightarrow}\ String{\isachardoublequoteclose}\isanewline}%
\SNIP{definition:dotBooleanParameter------------2}{%
\ \ \ \ \ \ \ \ \ \ \ \ \ \ {\isacharparenleft}{\kern0pt}{\isachardoublequoteopen}{\isacharparenleft}{\kern0pt}{\isadigit{1}}{\isacharparenleft}{\kern0pt}{\isacharunderscore}{\kern0pt}{\isacharparenright}{\kern0pt}{\isachardot}{\kern0pt}description\isactrlsub B\isactrlsub o\isactrlsub o\isactrlsub l\isactrlsub e\isactrlsub a\isactrlsub n\isactrlsub P\isactrlsub a\isactrlsub r\isactrlsub a\isactrlsub m\isactrlsub e\isactrlsub t\isactrlsub e\isactrlsub r{\isacharparenright}{\kern0pt}{\isachardoublequoteclose}\ {\isadigit{5}}{\isadigit{0}}{\isacharparenright}{\kern0pt}\ \isakeywordTWO{where}\isanewline}%
\SNIP{definition:dotBooleanParameter------------3}{%
\ \ {\isachardoublequoteopen}{\isacharparenleft}{\kern0pt}X{\isacharparenright}{\kern0pt}{\isachardot}{\kern0pt}description\isactrlsub B\isactrlsub o\isactrlsub o\isactrlsub l\isactrlsub e\isactrlsub a\isactrlsub n\isactrlsub P\isactrlsub a\isactrlsub r\isactrlsub a\isactrlsub m\isactrlsub e\isactrlsub t\isactrlsub e\isactrlsub r\ {\isasymequiv}\ eval{\isacharunderscore}{\kern0pt}extract\ X\isanewline}%
\SNIP{definition:dotBooleanParameter------------4}{%
\ \ \ \ \ \ \ \ \ \ \ \ \ \ \ \ \ \ \ \ \ \ \ \ {\isacharparenleft}{\kern0pt}deref{\isacharunderscore}{\kern0pt}oid\isactrlsub B\isactrlsub o\isactrlsub o\isactrlsub l\isactrlsub e\isactrlsub a\isactrlsub n\isactrlsub P\isactrlsub a\isactrlsub r\isactrlsub a\isactrlsub m\isactrlsub e\isactrlsub t\isactrlsub e\isactrlsub r\ post\isactrlsub s\isactrlsub t\isactrlsub a\isactrlsub t\isactrlsub e\isanewline}%
\SNIP{definition:dotBooleanParameter------------5}{%
\ \ \ \ \ \ \ \ \ \ \ \ \ \ \ \ \ \ \ \ \ \ \ \ \ \ {\isacharparenleft}{\kern0pt}select\isactrlsub B\isactrlsub o\isactrlsub o\isactrlsub l\isactrlsub e\isactrlsub a\isactrlsub n\isactrlsub P\isactrlsub a\isactrlsub r\isactrlsub a\isactrlsub m\isactrlsub e\isactrlsub t\isactrlsub e\isactrlsub r{\isasymD}{\isasymE}{\isasymS}{\isasymC}{\isasymR}{\isasymI}{\isasymP}{\isasymT}{\isasymI}{\isasymO}{\isasymN}\ reconst\isactrlsub {\isasymT}\isactrlsub {\isacharunderscore}{\kern0pt}\isactrlsub b\isactrlsub a\isactrlsub s\isactrlsub e{\isacharparenright}{\kern0pt}{\isacharparenright}{\kern0pt}{\isachardoublequoteclose}}%
\SNIP{definition:dotBooleanParameter------0}{%
\setisabellecontext{Brake{\isacharunderscore}{\kern0pt}System}%
\isakeywordONE{definition}\isamarkupfalse%
\ dot\isactrlsub B\isactrlsub o\isactrlsub o\isactrlsub l\isactrlsub e\isactrlsub a\isactrlsub n\isactrlsub P\isactrlsub a\isactrlsub r\isactrlsub a\isactrlsub m\isactrlsub e\isactrlsub t\isactrlsub e\isactrlsub r{\isasymV}{\isasymA}{\isasymL}{\isasymU}{\isasymE}\ {\isacharcolon}{\kern0pt}{\isacharcolon}{\kern0pt}\ {\isachardoublequoteopen}BooleanParameter\ {\isasymRightarrow}\ Boolean{\isachardoublequoteclose}\isanewline}%
\SNIP{definition:dotBooleanParameter------1}{%
\ \ \ \ \ \ \ \ \ \ \ \ \ \ {\isacharparenleft}{\kern0pt}{\isachardoublequoteopen}{\isacharparenleft}{\kern0pt}{\isadigit{1}}{\isacharparenleft}{\kern0pt}{\isacharunderscore}{\kern0pt}{\isacharparenright}{\kern0pt}{\isachardot}{\kern0pt}value\isactrlsub B\isactrlsub o\isactrlsub o\isactrlsub l\isactrlsub e\isactrlsub a\isactrlsub n\isactrlsub P\isactrlsub a\isactrlsub r\isactrlsub a\isactrlsub m\isactrlsub e\isactrlsub t\isactrlsub e\isactrlsub r{\isacharparenright}{\kern0pt}{\isachardoublequoteclose}\ {\isadigit{5}}{\isadigit{0}}{\isacharparenright}{\kern0pt}\ \isakeywordTWO{where}\isanewline}%
\SNIP{definition:dotBooleanParameter------2}{%
\ \ {\isachardoublequoteopen}{\isacharparenleft}{\kern0pt}X{\isacharparenright}{\kern0pt}{\isachardot}{\kern0pt}value\isactrlsub B\isactrlsub o\isactrlsub o\isactrlsub l\isactrlsub e\isactrlsub a\isactrlsub n\isactrlsub P\isactrlsub a\isactrlsub r\isactrlsub a\isactrlsub m\isactrlsub e\isactrlsub t\isactrlsub e\isactrlsub r\ {\isasymequiv}\ eval{\isacharunderscore}{\kern0pt}extract\ X\isanewline}%
\SNIP{definition:dotBooleanParameter------3}{%
\ \ \ \ \ \ \ \ \ \ \ \ \ \ \ \ \ \ \ \ \ \ \ \ {\isacharparenleft}{\kern0pt}deref{\isacharunderscore}{\kern0pt}oid\isactrlsub B\isactrlsub o\isactrlsub o\isactrlsub l\isactrlsub e\isactrlsub a\isactrlsub n\isactrlsub P\isactrlsub a\isactrlsub r\isactrlsub a\isactrlsub m\isactrlsub e\isactrlsub t\isactrlsub e\isactrlsub r\ post\isactrlsub s\isactrlsub t\isactrlsub a\isactrlsub t\isactrlsub e\isanewline}%
\SNIP{definition:dotBooleanParameter------4}{%
\ \ \ \ \ \ \ \ \ \ \ \ \ \ \ \ \ \ \ \ \ \ \ \ \ \ {\isacharparenleft}{\kern0pt}select\isactrlsub B\isactrlsub o\isactrlsub o\isactrlsub l\isactrlsub e\isactrlsub a\isactrlsub n\isactrlsub P\isactrlsub a\isactrlsub r\isactrlsub a\isactrlsub m\isactrlsub e\isactrlsub t\isactrlsub e\isactrlsub r{\isasymV}{\isasymA}{\isasymL}{\isasymU}{\isasymE}\ reconst\isactrlsub {\isasymT}\isactrlsub {\isacharunderscore}{\kern0pt}\isactrlsub b\isactrlsub a\isactrlsub s\isactrlsub e{\isacharparenright}{\kern0pt}{\isacharparenright}{\kern0pt}{\isachardoublequoteclose}}%
\SNIP{definition:dotBooleanParameter---at-pre-0}{%
\setisabellecontext{Brake{\isacharunderscore}{\kern0pt}System}%
\isakeywordONE{definition}\isamarkupfalse%
\ dot\isactrlsub B\isactrlsub o\isactrlsub o\isactrlsub l\isactrlsub e\isactrlsub a\isactrlsub n\isactrlsub P\isactrlsub a\isactrlsub r\isactrlsub a\isactrlsub m\isactrlsub e\isactrlsub t\isactrlsub e\isactrlsub r{\isasymI}{\isasymD}{\isacharunderscore}{\kern0pt}at{\isacharunderscore}{\kern0pt}pre\ {\isacharcolon}{\kern0pt}{\isacharcolon}{\kern0pt}\ {\isachardoublequoteopen}BooleanParameter\ {\isasymRightarrow}\ String{\isachardoublequoteclose}\isanewline}%
\SNIP{definition:dotBooleanParameter---at-pre-1}{%
\ \ \ \ \ \ \ \ \ \ \ \ \ \ {\isacharparenleft}{\kern0pt}{\isachardoublequoteopen}{\isacharparenleft}{\kern0pt}{\isadigit{1}}{\isacharparenleft}{\kern0pt}{\isacharunderscore}{\kern0pt}{\isacharparenright}{\kern0pt}{\isachardot}{\kern0pt}id\isactrlsub B\isactrlsub o\isactrlsub o\isactrlsub l\isactrlsub e\isactrlsub a\isactrlsub n\isactrlsub P\isactrlsub a\isactrlsub r\isactrlsub a\isactrlsub m\isactrlsub e\isactrlsub t\isactrlsub e\isactrlsub r{\isacharat}{\kern0pt}pre{\isacharparenright}{\kern0pt}{\isachardoublequoteclose}\ {\isadigit{5}}{\isadigit{0}}{\isacharparenright}{\kern0pt}\ \isakeywordTWO{where}\isanewline}%
\SNIP{definition:dotBooleanParameter---at-pre-2}{%
\ \ {\isachardoublequoteopen}{\isacharparenleft}{\kern0pt}X{\isacharparenright}{\kern0pt}{\isachardot}{\kern0pt}id\isactrlsub B\isactrlsub o\isactrlsub o\isactrlsub l\isactrlsub e\isactrlsub a\isactrlsub n\isactrlsub P\isactrlsub a\isactrlsub r\isactrlsub a\isactrlsub m\isactrlsub e\isactrlsub t\isactrlsub e\isactrlsub r{\isacharat}{\kern0pt}pre\ {\isasymequiv}\ eval{\isacharunderscore}{\kern0pt}extract\ X\isanewline}%
\SNIP{definition:dotBooleanParameter---at-pre-3}{%
\ \ \ \ \ \ \ \ \ \ \ \ \ \ \ \ \ \ \ \ \ \ \ \ {\isacharparenleft}{\kern0pt}deref{\isacharunderscore}{\kern0pt}oid\isactrlsub B\isactrlsub o\isactrlsub o\isactrlsub l\isactrlsub e\isactrlsub a\isactrlsub n\isactrlsub P\isactrlsub a\isactrlsub r\isactrlsub a\isactrlsub m\isactrlsub e\isactrlsub t\isactrlsub e\isactrlsub r\ pre\isactrlsub s\isactrlsub t\isactrlsub a\isactrlsub t\isactrlsub e\isanewline}%
\SNIP{definition:dotBooleanParameter---at-pre-4}{%
\ \ \ \ \ \ \ \ \ \ \ \ \ \ \ \ \ \ \ \ \ \ \ \ \ \ {\isacharparenleft}{\kern0pt}select\isactrlsub B\isactrlsub o\isactrlsub o\isactrlsub l\isactrlsub e\isactrlsub a\isactrlsub n\isactrlsub P\isactrlsub a\isactrlsub r\isactrlsub a\isactrlsub m\isactrlsub e\isactrlsub t\isactrlsub e\isactrlsub r{\isasymI}{\isasymD}\ reconst\isactrlsub {\isasymT}\isactrlsub {\isacharunderscore}{\kern0pt}\isactrlsub b\isactrlsub a\isactrlsub s\isactrlsub e{\isacharparenright}{\kern0pt}{\isacharparenright}{\kern0pt}{\isachardoublequoteclose}}%
\SNIP{definition:dotBooleanParameter-----at-pre-0}{%
\setisabellecontext{Brake{\isacharunderscore}{\kern0pt}System}%
\isakeywordONE{definition}\isamarkupfalse%
\ dot\isactrlsub B\isactrlsub o\isactrlsub o\isactrlsub l\isactrlsub e\isactrlsub a\isactrlsub n\isactrlsub P\isactrlsub a\isactrlsub r\isactrlsub a\isactrlsub m\isactrlsub e\isactrlsub t\isactrlsub e\isactrlsub r{\isasymN}{\isasymA}{\isasymM}{\isasymE}{\isacharunderscore}{\kern0pt}at{\isacharunderscore}{\kern0pt}pre\ {\isacharcolon}{\kern0pt}{\isacharcolon}{\kern0pt}\ {\isachardoublequoteopen}BooleanParameter\ {\isasymRightarrow}\ String{\isachardoublequoteclose}\isanewline}%
\SNIP{definition:dotBooleanParameter-----at-pre-1}{%
\ \ \ \ \ \ \ \ \ \ \ \ \ \ {\isacharparenleft}{\kern0pt}{\isachardoublequoteopen}{\isacharparenleft}{\kern0pt}{\isadigit{1}}{\isacharparenleft}{\kern0pt}{\isacharunderscore}{\kern0pt}{\isacharparenright}{\kern0pt}{\isachardot}{\kern0pt}name\isactrlsub B\isactrlsub o\isactrlsub o\isactrlsub l\isactrlsub e\isactrlsub a\isactrlsub n\isactrlsub P\isactrlsub a\isactrlsub r\isactrlsub a\isactrlsub m\isactrlsub e\isactrlsub t\isactrlsub e\isactrlsub r{\isacharat}{\kern0pt}pre{\isacharparenright}{\kern0pt}{\isachardoublequoteclose}\ {\isadigit{5}}{\isadigit{0}}{\isacharparenright}{\kern0pt}\ \isakeywordTWO{where}\isanewline}%
\SNIP{definition:dotBooleanParameter-----at-pre-2}{%
\ \ {\isachardoublequoteopen}{\isacharparenleft}{\kern0pt}X{\isacharparenright}{\kern0pt}{\isachardot}{\kern0pt}name\isactrlsub B\isactrlsub o\isactrlsub o\isactrlsub l\isactrlsub e\isactrlsub a\isactrlsub n\isactrlsub P\isactrlsub a\isactrlsub r\isactrlsub a\isactrlsub m\isactrlsub e\isactrlsub t\isactrlsub e\isactrlsub r{\isacharat}{\kern0pt}pre\ {\isasymequiv}\ eval{\isacharunderscore}{\kern0pt}extract\ X\isanewline}%
\SNIP{definition:dotBooleanParameter-----at-pre-3}{%
\ \ \ \ \ \ \ \ \ \ \ \ \ \ \ \ \ \ \ \ \ \ \ \ {\isacharparenleft}{\kern0pt}deref{\isacharunderscore}{\kern0pt}oid\isactrlsub B\isactrlsub o\isactrlsub o\isactrlsub l\isactrlsub e\isactrlsub a\isactrlsub n\isactrlsub P\isactrlsub a\isactrlsub r\isactrlsub a\isactrlsub m\isactrlsub e\isactrlsub t\isactrlsub e\isactrlsub r\ pre\isactrlsub s\isactrlsub t\isactrlsub a\isactrlsub t\isactrlsub e\isanewline}%
\SNIP{definition:dotBooleanParameter-----at-pre-4}{%
\ \ \ \ \ \ \ \ \ \ \ \ \ \ \ \ \ \ \ \ \ \ \ \ \ \ {\isacharparenleft}{\kern0pt}select\isactrlsub B\isactrlsub o\isactrlsub o\isactrlsub l\isactrlsub e\isactrlsub a\isactrlsub n\isactrlsub P\isactrlsub a\isactrlsub r\isactrlsub a\isactrlsub m\isactrlsub e\isactrlsub t\isactrlsub e\isactrlsub r{\isasymN}{\isasymA}{\isasymM}{\isasymE}\ reconst\isactrlsub {\isasymT}\isactrlsub {\isacharunderscore}{\kern0pt}\isactrlsub b\isactrlsub a\isactrlsub s\isactrlsub e{\isacharparenright}{\kern0pt}{\isacharparenright}{\kern0pt}{\isachardoublequoteclose}}%
\SNIP{definition:dotBooleanParameter------------at-pre-0}{%
\setisabellecontext{Brake{\isacharunderscore}{\kern0pt}System}%
\isakeywordONE{definition}\isamarkupfalse%
\ dot\isactrlsub B\isactrlsub o\isactrlsub o\isactrlsub l\isactrlsub e\isactrlsub a\isactrlsub n\isactrlsub P\isactrlsub a\isactrlsub r\isactrlsub a\isactrlsub m\isactrlsub e\isactrlsub t\isactrlsub e\isactrlsub r{\isasymD}{\isasymE}{\isasymS}{\isasymC}{\isasymR}{\isasymI}{\isasymP}{\isasymT}{\isasymI}{\isasymO}{\isasymN}{\isacharunderscore}{\kern0pt}at{\isacharunderscore}{\kern0pt}pre\ {\isacharcolon}{\kern0pt}{\isacharcolon}{\kern0pt}\isanewline}%
\SNIP{definition:dotBooleanParameter------------at-pre-1}{%
\ \ {\isachardoublequoteopen}BooleanParameter\ {\isasymRightarrow}\ String{\isachardoublequoteclose}\isanewline}%
\SNIP{definition:dotBooleanParameter------------at-pre-2}{%
\ \ \ \ \ \ \ \ \ \ \ \ \ \ {\isacharparenleft}{\kern0pt}{\isachardoublequoteopen}{\isacharparenleft}{\kern0pt}{\isadigit{1}}{\isacharparenleft}{\kern0pt}{\isacharunderscore}{\kern0pt}{\isacharparenright}{\kern0pt}{\isachardot}{\kern0pt}description\isactrlsub B\isactrlsub o\isactrlsub o\isactrlsub l\isactrlsub e\isactrlsub a\isactrlsub n\isactrlsub P\isactrlsub a\isactrlsub r\isactrlsub a\isactrlsub m\isactrlsub e\isactrlsub t\isactrlsub e\isactrlsub r{\isacharat}{\kern0pt}pre{\isacharparenright}{\kern0pt}{\isachardoublequoteclose}\ {\isadigit{5}}{\isadigit{0}}{\isacharparenright}{\kern0pt}\ \isakeywordTWO{where}\isanewline}%
\SNIP{definition:dotBooleanParameter------------at-pre-3}{%
\ \ {\isachardoublequoteopen}{\isacharparenleft}{\kern0pt}X{\isacharparenright}{\kern0pt}{\isachardot}{\kern0pt}description\isactrlsub B\isactrlsub o\isactrlsub o\isactrlsub l\isactrlsub e\isactrlsub a\isactrlsub n\isactrlsub P\isactrlsub a\isactrlsub r\isactrlsub a\isactrlsub m\isactrlsub e\isactrlsub t\isactrlsub e\isactrlsub r{\isacharat}{\kern0pt}pre\ {\isasymequiv}\ eval{\isacharunderscore}{\kern0pt}extract\ X\isanewline}%
\SNIP{definition:dotBooleanParameter------------at-pre-4}{%
\ \ \ \ \ \ \ \ \ \ \ \ \ \ \ \ \ \ \ \ \ \ \ \ {\isacharparenleft}{\kern0pt}deref{\isacharunderscore}{\kern0pt}oid\isactrlsub B\isactrlsub o\isactrlsub o\isactrlsub l\isactrlsub e\isactrlsub a\isactrlsub n\isactrlsub P\isactrlsub a\isactrlsub r\isactrlsub a\isactrlsub m\isactrlsub e\isactrlsub t\isactrlsub e\isactrlsub r\ pre\isactrlsub s\isactrlsub t\isactrlsub a\isactrlsub t\isactrlsub e\isanewline}%
\SNIP{definition:dotBooleanParameter------------at-pre-5}{%
\ \ \ \ \ \ \ \ \ \ \ \ \ \ \ \ \ \ \ \ \ \ \ \ \ \ {\isacharparenleft}{\kern0pt}select\isactrlsub B\isactrlsub o\isactrlsub o\isactrlsub l\isactrlsub e\isactrlsub a\isactrlsub n\isactrlsub P\isactrlsub a\isactrlsub r\isactrlsub a\isactrlsub m\isactrlsub e\isactrlsub t\isactrlsub e\isactrlsub r{\isasymD}{\isasymE}{\isasymS}{\isasymC}{\isasymR}{\isasymI}{\isasymP}{\isasymT}{\isasymI}{\isasymO}{\isasymN}\ reconst\isactrlsub {\isasymT}\isactrlsub {\isacharunderscore}{\kern0pt}\isactrlsub b\isactrlsub a\isactrlsub s\isactrlsub e{\isacharparenright}{\kern0pt}{\isacharparenright}{\kern0pt}{\isachardoublequoteclose}}%
\SNIP{definition:dotBooleanParameter------at-pre-0}{%
\setisabellecontext{Brake{\isacharunderscore}{\kern0pt}System}%
\isakeywordONE{definition}\isamarkupfalse%
\ dot\isactrlsub B\isactrlsub o\isactrlsub o\isactrlsub l\isactrlsub e\isactrlsub a\isactrlsub n\isactrlsub P\isactrlsub a\isactrlsub r\isactrlsub a\isactrlsub m\isactrlsub e\isactrlsub t\isactrlsub e\isactrlsub r{\isasymV}{\isasymA}{\isasymL}{\isasymU}{\isasymE}{\isacharunderscore}{\kern0pt}at{\isacharunderscore}{\kern0pt}pre\ {\isacharcolon}{\kern0pt}{\isacharcolon}{\kern0pt}\ {\isachardoublequoteopen}BooleanParameter\ {\isasymRightarrow}\ Boolean{\isachardoublequoteclose}\isanewline}%
\SNIP{definition:dotBooleanParameter------at-pre-1}{%
\ \ \ \ \ \ \ \ \ \ \ \ \ \ {\isacharparenleft}{\kern0pt}{\isachardoublequoteopen}{\isacharparenleft}{\kern0pt}{\isadigit{1}}{\isacharparenleft}{\kern0pt}{\isacharunderscore}{\kern0pt}{\isacharparenright}{\kern0pt}{\isachardot}{\kern0pt}value\isactrlsub B\isactrlsub o\isactrlsub o\isactrlsub l\isactrlsub e\isactrlsub a\isactrlsub n\isactrlsub P\isactrlsub a\isactrlsub r\isactrlsub a\isactrlsub m\isactrlsub e\isactrlsub t\isactrlsub e\isactrlsub r{\isacharat}{\kern0pt}pre{\isacharparenright}{\kern0pt}{\isachardoublequoteclose}\ {\isadigit{5}}{\isadigit{0}}{\isacharparenright}{\kern0pt}\ \isakeywordTWO{where}\isanewline}%
\SNIP{definition:dotBooleanParameter------at-pre-2}{%
\ \ {\isachardoublequoteopen}{\isacharparenleft}{\kern0pt}X{\isacharparenright}{\kern0pt}{\isachardot}{\kern0pt}value\isactrlsub B\isactrlsub o\isactrlsub o\isactrlsub l\isactrlsub e\isactrlsub a\isactrlsub n\isactrlsub P\isactrlsub a\isactrlsub r\isactrlsub a\isactrlsub m\isactrlsub e\isactrlsub t\isactrlsub e\isactrlsub r{\isacharat}{\kern0pt}pre\ {\isasymequiv}\ eval{\isacharunderscore}{\kern0pt}extract\ X\isanewline}%
\SNIP{definition:dotBooleanParameter------at-pre-3}{%
\ \ \ \ \ \ \ \ \ \ \ \ \ \ \ \ \ \ \ \ \ \ \ \ {\isacharparenleft}{\kern0pt}deref{\isacharunderscore}{\kern0pt}oid\isactrlsub B\isactrlsub o\isactrlsub o\isactrlsub l\isactrlsub e\isactrlsub a\isactrlsub n\isactrlsub P\isactrlsub a\isactrlsub r\isactrlsub a\isactrlsub m\isactrlsub e\isactrlsub t\isactrlsub e\isactrlsub r\ pre\isactrlsub s\isactrlsub t\isactrlsub a\isactrlsub t\isactrlsub e\isanewline}%
\SNIP{definition:dotBooleanParameter------at-pre-4}{%
\ \ \ \ \ \ \ \ \ \ \ \ \ \ \ \ \ \ \ \ \ \ \ \ \ \ {\isacharparenleft}{\kern0pt}select\isactrlsub B\isactrlsub o\isactrlsub o\isactrlsub l\isactrlsub e\isactrlsub a\isactrlsub n\isactrlsub P\isactrlsub a\isactrlsub r\isactrlsub a\isactrlsub m\isactrlsub e\isactrlsub t\isactrlsub e\isactrlsub r{\isasymV}{\isasymA}{\isasymL}{\isasymU}{\isasymE}\ reconst\isactrlsub {\isasymT}\isactrlsub {\isacharunderscore}{\kern0pt}\isactrlsub b\isactrlsub a\isactrlsub s\isactrlsub e{\isacharparenright}{\kern0pt}{\isacharparenright}{\kern0pt}{\isachardoublequoteclose}}%
\SNIP{definition:dotCAD-Model---0}{%
\setisabellecontext{Brake{\isacharunderscore}{\kern0pt}System}%
\isakeywordONE{definition}\isamarkupfalse%
\ dot\isactrlsub C\isactrlsub A\isactrlsub D\isactrlsub {\isacharunderscore}{\kern0pt}\isactrlsub M\isactrlsub o\isactrlsub d\isactrlsub e\isactrlsub l{\isasymI}{\isasymD}\ {\isacharcolon}{\kern0pt}{\isacharcolon}{\kern0pt}\ {\isachardoublequoteopen}CAD{\isacharunderscore}{\kern0pt}Model\ {\isasymRightarrow}\ String{\isachardoublequoteclose}\isanewline}%
\SNIP{definition:dotCAD-Model---1}{%
\ \ \ \ \ \ \ \ \ \ \ \ \ \ {\isacharparenleft}{\kern0pt}{\isachardoublequoteopen}{\isacharparenleft}{\kern0pt}{\isadigit{1}}{\isacharparenleft}{\kern0pt}{\isacharunderscore}{\kern0pt}{\isacharparenright}{\kern0pt}{\isachardot}{\kern0pt}id\isactrlsub C\isactrlsub A\isactrlsub D\isactrlsub {\isacharprime}{\kern0pt}{\isacharunderscore}{\kern0pt}\isactrlsub M\isactrlsub o\isactrlsub d\isactrlsub e\isactrlsub l{\isacharparenright}{\kern0pt}{\isachardoublequoteclose}\ {\isadigit{5}}{\isadigit{0}}{\isacharparenright}{\kern0pt}\ \isakeywordTWO{where}\isanewline}%
\SNIP{definition:dotCAD-Model---2}{%
\ \ {\isachardoublequoteopen}{\isacharparenleft}{\kern0pt}X{\isacharparenright}{\kern0pt}{\isachardot}{\kern0pt}id\isactrlsub C\isactrlsub A\isactrlsub D\isactrlsub {\isacharunderscore}{\kern0pt}\isactrlsub M\isactrlsub o\isactrlsub d\isactrlsub e\isactrlsub l\ {\isasymequiv}\ eval{\isacharunderscore}{\kern0pt}extract\ X\isanewline}%
\SNIP{definition:dotCAD-Model---3}{%
\ \ \ \ \ \ \ \ \ \ \ \ \ \ \ \ \ \ \ \ \ \ \ \ {\isacharparenleft}{\kern0pt}deref{\isacharunderscore}{\kern0pt}oid\isactrlsub C\isactrlsub A\isactrlsub D\isactrlsub {\isacharunderscore}{\kern0pt}\isactrlsub M\isactrlsub o\isactrlsub d\isactrlsub e\isactrlsub l\ post\isactrlsub s\isactrlsub t\isactrlsub a\isactrlsub t\isactrlsub e\isanewline}%
\SNIP{definition:dotCAD-Model---4}{%
\ \ \ \ \ \ \ \ \ \ \ \ \ \ \ \ \ \ \ \ \ \ \ \ \ \ {\isacharparenleft}{\kern0pt}select\isactrlsub C\isactrlsub A\isactrlsub D\isactrlsub {\isacharunderscore}{\kern0pt}\isactrlsub M\isactrlsub o\isactrlsub d\isactrlsub e\isactrlsub l{\isasymI}{\isasymD}\ reconst\isactrlsub {\isasymT}\isactrlsub {\isacharunderscore}{\kern0pt}\isactrlsub b\isactrlsub a\isactrlsub s\isactrlsub e{\isacharparenright}{\kern0pt}{\isacharparenright}{\kern0pt}{\isachardoublequoteclose}}%
\SNIP{definition:dotCAD-Model-----0}{%
\setisabellecontext{Brake{\isacharunderscore}{\kern0pt}System}%
\isakeywordONE{definition}\isamarkupfalse%
\ dot\isactrlsub C\isactrlsub A\isactrlsub D\isactrlsub {\isacharunderscore}{\kern0pt}\isactrlsub M\isactrlsub o\isactrlsub d\isactrlsub e\isactrlsub l{\isasymN}{\isasymA}{\isasymM}{\isasymE}\ {\isacharcolon}{\kern0pt}{\isacharcolon}{\kern0pt}\ {\isachardoublequoteopen}CAD{\isacharunderscore}{\kern0pt}Model\ {\isasymRightarrow}\ String{\isachardoublequoteclose}\isanewline}%
\SNIP{definition:dotCAD-Model-----1}{%
\ \ \ \ \ \ \ \ \ \ \ \ \ \ {\isacharparenleft}{\kern0pt}{\isachardoublequoteopen}{\isacharparenleft}{\kern0pt}{\isadigit{1}}{\isacharparenleft}{\kern0pt}{\isacharunderscore}{\kern0pt}{\isacharparenright}{\kern0pt}{\isachardot}{\kern0pt}name\isactrlsub C\isactrlsub A\isactrlsub D\isactrlsub {\isacharprime}{\kern0pt}{\isacharunderscore}{\kern0pt}\isactrlsub M\isactrlsub o\isactrlsub d\isactrlsub e\isactrlsub l{\isacharparenright}{\kern0pt}{\isachardoublequoteclose}\ {\isadigit{5}}{\isadigit{0}}{\isacharparenright}{\kern0pt}\ \isakeywordTWO{where}\isanewline}%
\SNIP{definition:dotCAD-Model-----2}{%
\ \ {\isachardoublequoteopen}{\isacharparenleft}{\kern0pt}X{\isacharparenright}{\kern0pt}{\isachardot}{\kern0pt}name\isactrlsub C\isactrlsub A\isactrlsub D\isactrlsub {\isacharunderscore}{\kern0pt}\isactrlsub M\isactrlsub o\isactrlsub d\isactrlsub e\isactrlsub l\ {\isasymequiv}\ eval{\isacharunderscore}{\kern0pt}extract\ X\isanewline}%
\SNIP{definition:dotCAD-Model-----3}{%
\ \ \ \ \ \ \ \ \ \ \ \ \ \ \ \ \ \ \ \ \ \ \ \ {\isacharparenleft}{\kern0pt}deref{\isacharunderscore}{\kern0pt}oid\isactrlsub C\isactrlsub A\isactrlsub D\isactrlsub {\isacharunderscore}{\kern0pt}\isactrlsub M\isactrlsub o\isactrlsub d\isactrlsub e\isactrlsub l\ post\isactrlsub s\isactrlsub t\isactrlsub a\isactrlsub t\isactrlsub e\isanewline}%
\SNIP{definition:dotCAD-Model-----4}{%
\ \ \ \ \ \ \ \ \ \ \ \ \ \ \ \ \ \ \ \ \ \ \ \ \ \ {\isacharparenleft}{\kern0pt}select\isactrlsub C\isactrlsub A\isactrlsub D\isactrlsub {\isacharunderscore}{\kern0pt}\isactrlsub M\isactrlsub o\isactrlsub d\isactrlsub e\isactrlsub l{\isasymN}{\isasymA}{\isasymM}{\isasymE}\ reconst\isactrlsub {\isasymT}\isactrlsub {\isacharunderscore}{\kern0pt}\isactrlsub b\isactrlsub a\isactrlsub s\isactrlsub e{\isacharparenright}{\kern0pt}{\isacharparenright}{\kern0pt}{\isachardoublequoteclose}}%
\SNIP{definition:deref-assocs2-----------0}{%
\setisabellecontext{Brake{\isacharunderscore}{\kern0pt}System}%
\isakeywordONE{definition}\isamarkupfalse%
\ deref{\isacharunderscore}{\kern0pt}assocs\isactrlsub {\isadigit{2}}{\isasymN}{\isasymA}{\isasymM}{\isasymE}{\isasymS}{\isasymP}{\isasymA}{\isasymC}{\isasymE}{\isasymS}\ {\isacharcolon}{\kern0pt}{\isacharcolon}{\kern0pt}\ {\isachardoublequoteopen}{\isacharparenleft}{\kern0pt}{\isacharparenleft}{\kern0pt}{\isasymAA}{\isacharcomma}{\kern0pt}\ {\isasymAA}\ state{\isacharparenright}{\kern0pt}\ val{\isacharparenright}{\kern0pt}\ {\isasymRightarrow}\isanewline}%
\SNIP{definition:deref-assocs2-----------1}{%
\ \ \ \ \ \ \ \ \ \ \ \ \ \ \ \ \ \ \ \ \ \ \ \ \ \ \ \ \ \ \ \ \ \ \ \ \ \ \ \ \ \ \ \ {\isacharparenleft}{\kern0pt}oid\ list\ {\isasymRightarrow}\ {\isacharparenleft}{\kern0pt}{\isasymAA}{\isacharcomma}{\kern0pt}\ {\isacharprime}{\kern0pt}a{\isacharcolon}{\kern0pt}{\isacharcolon}{\kern0pt}null{\isacharparenright}{\kern0pt}\ val{\isacharparenright}{\kern0pt}\ {\isasymRightarrow}\isanewline}%
\SNIP{definition:deref-assocs2-----------2}{%
\ \ \ \ \ \ \ \ \ \ \ \ \ \ \ \ \ \ \ \ \ \ \ \ \ \ \ \ \ \ \ \ \ \ \ \ \ \ \ \ \ \ \ \ {\isasymT}\isactrlsub C\isactrlsub A\isactrlsub D\isactrlsub {\isacharunderscore}{\kern0pt}\isactrlsub M\isactrlsub o\isactrlsub d\isactrlsub e\isactrlsub l\ {\isasymRightarrow}\ {\isacharparenleft}{\kern0pt}{\isasymAA}{\isacharcomma}{\kern0pt}\ {\isacharprime}{\kern0pt}a{\isacharparenright}{\kern0pt}\ val{\isachardoublequoteclose}\ \isakeywordTWO{where}\isanewline}%
\SNIP{definition:deref-assocs2-----------3}{%
\ \ {\isachardoublequoteopen}deref{\isacharunderscore}{\kern0pt}assocs\isactrlsub {\isadigit{2}}{\isasymN}{\isasymA}{\isasymM}{\isasymE}{\isasymS}{\isasymP}{\isasymA}{\isasymC}{\isasymE}{\isasymS}\ fst\isactrlsub s\isactrlsub n\isactrlsub d\ f\ {\isasymequiv}\ {\isacharparenleft}{\kern0pt}{\isasymlambda}\ mk\isactrlsub C\isactrlsub A\isactrlsub D\isactrlsub {\isacharunderscore}{\kern0pt}\isactrlsub M\isactrlsub o\isactrlsub d\isactrlsub e\isactrlsub l\ {\isacharparenleft}{\kern0pt}oid{\isacharcolon}{\kern0pt}{\isacharcolon}{\kern0pt}oid{\isacharparenright}{\kern0pt}\isanewline}%
\SNIP{definition:deref-assocs2-----------4}{%
\ \ \ \ \ \ {\isacharparenleft}{\kern0pt}{\isacharunderscore}{\kern0pt}{\isacharcolon}{\kern0pt}{\isacharcolon}{\kern0pt}{\isasymlangle}string{\isasymrangle}\isactrlsub {\isasymbottom}{\isacharparenright}{\kern0pt}\ {\isacharparenleft}{\kern0pt}{\isacharunderscore}{\kern0pt}{\isacharcolon}{\kern0pt}{\isacharcolon}{\kern0pt}{\isasymlangle}string{\isasymrangle}\isactrlsub {\isasymbottom}{\isacharparenright}{\kern0pt}\ {\isasymRightarrow}\isanewline}%
\SNIP{definition:deref-assocs2-----------5}{%
\ \ \ \ \ \ \ \ deref{\isacharunderscore}{\kern0pt}assocs\ fst\isactrlsub s\isactrlsub n\isactrlsub d\ switch\isactrlsub {\isadigit{2}}{\isacharunderscore}{\kern0pt}{\isadigit{1}}\ oid\isactrlsub C\isactrlsub A\isactrlsub D\isactrlsub {\isacharunderscore}{\kern0pt}\isactrlsub M\isactrlsub o\isactrlsub d\isactrlsub e\isactrlsub l{\isasymN}{\isasymA}{\isasymM}{\isasymE}{\isasymS}{\isasymP}{\isasymA}{\isasymC}{\isasymE}{\isasymS}\ f\ oid{\isacharparenright}{\kern0pt}{\isachardoublequoteclose}}%
\SNIP{text:06575a-0}{%
\setisabellecontext{Brake{\isacharunderscore}{\kern0pt}System}%
Accessor for CAD{\isacharunderscore}{\kern0pt}Model's association {\isasymN}{\isasymA}{\isasymM}{\isasymE}{\isasymS}{\isasymP}{\isasymA}{\isasymC}{\isasymE}{\isasymS} to Namespace\isamarkuptrue%
}%
\SNIP{definition:dotCAD-Model-----------0}{%
\setisabellecontext{Brake{\isacharunderscore}{\kern0pt}System}%
\isakeywordONE{definition}\isamarkupfalse%
\ dot\isactrlsub C\isactrlsub A\isactrlsub D\isactrlsub {\isacharunderscore}{\kern0pt}\isactrlsub M\isactrlsub o\isactrlsub d\isactrlsub e\isactrlsub l{\isasymN}{\isasymA}{\isasymM}{\isasymE}{\isasymS}{\isasymP}{\isasymA}{\isasymC}{\isasymE}{\isasymS}\ {\isacharcolon}{\kern0pt}{\isacharcolon}{\kern0pt}\ {\isachardoublequoteopen}CAD{\isacharunderscore}{\kern0pt}Model\ {\isasymRightarrow}\ Set{\isacharunderscore}{\kern0pt}Namespace{\isachardoublequoteclose}\isanewline}%
\SNIP{definition:dotCAD-Model-----------1}{%
\ \ \ \ \ \ \ \ \ \ \ \ \ \ {\isacharparenleft}{\kern0pt}{\isachardoublequoteopen}{\isacharparenleft}{\kern0pt}{\isadigit{1}}{\isacharparenleft}{\kern0pt}{\isacharunderscore}{\kern0pt}{\isacharparenright}{\kern0pt}{\isachardot}{\kern0pt}namespaces{\isacharparenright}{\kern0pt}{\isachardoublequoteclose}\ {\isadigit{5}}{\isadigit{0}}{\isacharparenright}{\kern0pt}\ \isakeywordTWO{where}\isanewline}%
\SNIP{definition:dotCAD-Model-----------2}{%
\ \ {\isachardoublequoteopen}{\isacharparenleft}{\kern0pt}X{\isacharparenright}{\kern0pt}{\isachardot}{\kern0pt}namespaces\ {\isasymequiv}\ eval{\isacharunderscore}{\kern0pt}extract\ X\isanewline}%
\SNIP{definition:dotCAD-Model-----------3}{%
\ \ \ \ \ \ \ \ \ \ \ \ \ \ \ \ \ \ \ \ {\isacharparenleft}{\kern0pt}deref{\isacharunderscore}{\kern0pt}oid\isactrlsub C\isactrlsub A\isactrlsub D\isactrlsub {\isacharunderscore}{\kern0pt}\isactrlsub M\isactrlsub o\isactrlsub d\isactrlsub e\isactrlsub l\ post\isactrlsub s\isactrlsub t\isactrlsub a\isactrlsub t\isactrlsub e\isanewline}%
\SNIP{definition:dotCAD-Model-----------4}{%
\ \ \ \ \ \ \ \ \ \ \ \ \ \ \ \ \ \ \ \ \ \ {\isacharparenleft}{\kern0pt}deref{\isacharunderscore}{\kern0pt}assocs\isactrlsub {\isadigit{2}}{\isasymN}{\isasymA}{\isasymM}{\isasymE}{\isasymS}{\isasymP}{\isasymA}{\isasymC}{\isasymE}{\isasymS}\ post\isactrlsub s\isactrlsub t\isactrlsub a\isactrlsub t\isactrlsub e\isanewline}%
\SNIP{definition:dotCAD-Model-----------5}{%
\ \ \ \ \ \ \ \ \ \ \ \ \ \ \ \ \ \ \ \ \ \ \ \ {\isacharparenleft}{\kern0pt}select\isactrlsub C\isactrlsub A\isactrlsub D\isactrlsub {\isacharunderscore}{\kern0pt}\isactrlsub M\isactrlsub o\isactrlsub d\isactrlsub e\isactrlsub l{\isasymN}{\isasymA}{\isasymM}{\isasymE}{\isasymS}{\isasymP}{\isasymA}{\isasymC}{\isasymE}{\isasymS}\isanewline}%
\SNIP{definition:dotCAD-Model-----------6}{%
\ \ \ \ \ \ \ \ \ \ \ \ \ \ \ \ \ \ \ \ \ \ \ \ \ \ {\isacharparenleft}{\kern0pt}deref{\isacharunderscore}{\kern0pt}oid\isactrlsub N\isactrlsub a\isactrlsub m\isactrlsub e\isactrlsub s\isactrlsub p\isactrlsub a\isactrlsub c\isactrlsub e\ post\isactrlsub s\isactrlsub t\isactrlsub a\isactrlsub t\isactrlsub e{\isacharparenright}{\kern0pt}{\isacharparenright}{\kern0pt}{\isacharparenright}{\kern0pt}{\isacharparenright}{\kern0pt}{\isachardoublequoteclose}}%
\SNIP{definition:dotCAD-Model---at-pre-0}{%
\setisabellecontext{Brake{\isacharunderscore}{\kern0pt}System}%
\isakeywordONE{definition}\isamarkupfalse%
\ dot\isactrlsub C\isactrlsub A\isactrlsub D\isactrlsub {\isacharunderscore}{\kern0pt}\isactrlsub M\isactrlsub o\isactrlsub d\isactrlsub e\isactrlsub l{\isasymI}{\isasymD}{\isacharunderscore}{\kern0pt}at{\isacharunderscore}{\kern0pt}pre\ {\isacharcolon}{\kern0pt}{\isacharcolon}{\kern0pt}\ {\isachardoublequoteopen}CAD{\isacharunderscore}{\kern0pt}Model\ {\isasymRightarrow}\ String{\isachardoublequoteclose}\isanewline}%
\SNIP{definition:dotCAD-Model---at-pre-1}{%
\ \ \ \ \ \ \ \ \ \ \ \ \ \ {\isacharparenleft}{\kern0pt}{\isachardoublequoteopen}{\isacharparenleft}{\kern0pt}{\isadigit{1}}{\isacharparenleft}{\kern0pt}{\isacharunderscore}{\kern0pt}{\isacharparenright}{\kern0pt}{\isachardot}{\kern0pt}id\isactrlsub C\isactrlsub A\isactrlsub D\isactrlsub {\isacharprime}{\kern0pt}{\isacharunderscore}{\kern0pt}\isactrlsub M\isactrlsub o\isactrlsub d\isactrlsub e\isactrlsub l{\isacharat}{\kern0pt}pre{\isacharparenright}{\kern0pt}{\isachardoublequoteclose}\ {\isadigit{5}}{\isadigit{0}}{\isacharparenright}{\kern0pt}\ \isakeywordTWO{where}\isanewline}%
\SNIP{definition:dotCAD-Model---at-pre-2}{%
\ \ {\isachardoublequoteopen}{\isacharparenleft}{\kern0pt}X{\isacharparenright}{\kern0pt}{\isachardot}{\kern0pt}id\isactrlsub C\isactrlsub A\isactrlsub D\isactrlsub {\isacharunderscore}{\kern0pt}\isactrlsub M\isactrlsub o\isactrlsub d\isactrlsub e\isactrlsub l{\isacharat}{\kern0pt}pre\ {\isasymequiv}\ eval{\isacharunderscore}{\kern0pt}extract\ X\isanewline}%
\SNIP{definition:dotCAD-Model---at-pre-3}{%
\ \ \ \ \ \ \ \ \ \ \ \ \ \ \ \ \ \ \ \ \ \ \ \ {\isacharparenleft}{\kern0pt}deref{\isacharunderscore}{\kern0pt}oid\isactrlsub C\isactrlsub A\isactrlsub D\isactrlsub {\isacharunderscore}{\kern0pt}\isactrlsub M\isactrlsub o\isactrlsub d\isactrlsub e\isactrlsub l\ pre\isactrlsub s\isactrlsub t\isactrlsub a\isactrlsub t\isactrlsub e\isanewline}%
\SNIP{definition:dotCAD-Model---at-pre-4}{%
\ \ \ \ \ \ \ \ \ \ \ \ \ \ \ \ \ \ \ \ \ \ \ \ \ \ {\isacharparenleft}{\kern0pt}select\isactrlsub C\isactrlsub A\isactrlsub D\isactrlsub {\isacharunderscore}{\kern0pt}\isactrlsub M\isactrlsub o\isactrlsub d\isactrlsub e\isactrlsub l{\isasymI}{\isasymD}\ reconst\isactrlsub {\isasymT}\isactrlsub {\isacharunderscore}{\kern0pt}\isactrlsub b\isactrlsub a\isactrlsub s\isactrlsub e{\isacharparenright}{\kern0pt}{\isacharparenright}{\kern0pt}{\isachardoublequoteclose}}%
\SNIP{definition:dotCAD-Model-----at-pre-0}{%
\setisabellecontext{Brake{\isacharunderscore}{\kern0pt}System}%
\isakeywordONE{definition}\isamarkupfalse%
\ dot\isactrlsub C\isactrlsub A\isactrlsub D\isactrlsub {\isacharunderscore}{\kern0pt}\isactrlsub M\isactrlsub o\isactrlsub d\isactrlsub e\isactrlsub l{\isasymN}{\isasymA}{\isasymM}{\isasymE}{\isacharunderscore}{\kern0pt}at{\isacharunderscore}{\kern0pt}pre\ {\isacharcolon}{\kern0pt}{\isacharcolon}{\kern0pt}\ {\isachardoublequoteopen}CAD{\isacharunderscore}{\kern0pt}Model\ {\isasymRightarrow}\ String{\isachardoublequoteclose}\isanewline}%
\SNIP{definition:dotCAD-Model-----at-pre-1}{%
\ \ \ \ \ \ \ \ \ \ \ \ \ \ {\isacharparenleft}{\kern0pt}{\isachardoublequoteopen}{\isacharparenleft}{\kern0pt}{\isadigit{1}}{\isacharparenleft}{\kern0pt}{\isacharunderscore}{\kern0pt}{\isacharparenright}{\kern0pt}{\isachardot}{\kern0pt}name\isactrlsub C\isactrlsub A\isactrlsub D\isactrlsub {\isacharprime}{\kern0pt}{\isacharunderscore}{\kern0pt}\isactrlsub M\isactrlsub o\isactrlsub d\isactrlsub e\isactrlsub l{\isacharat}{\kern0pt}pre{\isacharparenright}{\kern0pt}{\isachardoublequoteclose}\ {\isadigit{5}}{\isadigit{0}}{\isacharparenright}{\kern0pt}\ \isakeywordTWO{where}\isanewline}%
\SNIP{definition:dotCAD-Model-----at-pre-2}{%
\ \ {\isachardoublequoteopen}{\isacharparenleft}{\kern0pt}X{\isacharparenright}{\kern0pt}{\isachardot}{\kern0pt}name\isactrlsub C\isactrlsub A\isactrlsub D\isactrlsub {\isacharunderscore}{\kern0pt}\isactrlsub M\isactrlsub o\isactrlsub d\isactrlsub e\isactrlsub l{\isacharat}{\kern0pt}pre\ {\isasymequiv}\ eval{\isacharunderscore}{\kern0pt}extract\ X\isanewline}%
\SNIP{definition:dotCAD-Model-----at-pre-3}{%
\ \ \ \ \ \ \ \ \ \ \ \ \ \ \ \ \ \ \ \ \ \ \ \ {\isacharparenleft}{\kern0pt}deref{\isacharunderscore}{\kern0pt}oid\isactrlsub C\isactrlsub A\isactrlsub D\isactrlsub {\isacharunderscore}{\kern0pt}\isactrlsub M\isactrlsub o\isactrlsub d\isactrlsub e\isactrlsub l\ pre\isactrlsub s\isactrlsub t\isactrlsub a\isactrlsub t\isactrlsub e\isanewline}%
\SNIP{definition:dotCAD-Model-----at-pre-4}{%
\ \ \ \ \ \ \ \ \ \ \ \ \ \ \ \ \ \ \ \ \ \ \ \ \ \ {\isacharparenleft}{\kern0pt}select\isactrlsub C\isactrlsub A\isactrlsub D\isactrlsub {\isacharunderscore}{\kern0pt}\isactrlsub M\isactrlsub o\isactrlsub d\isactrlsub e\isactrlsub l{\isasymN}{\isasymA}{\isasymM}{\isasymE}\ reconst\isactrlsub {\isasymT}\isactrlsub {\isacharunderscore}{\kern0pt}\isactrlsub b\isactrlsub a\isactrlsub s\isactrlsub e{\isacharparenright}{\kern0pt}{\isacharparenright}{\kern0pt}{\isachardoublequoteclose}}%
\SNIP{definition:dotCAD-Model-----------at-pre-0}{%
\setisabellecontext{Brake{\isacharunderscore}{\kern0pt}System}%
\isakeywordONE{definition}\isamarkupfalse%
\ dot\isactrlsub C\isactrlsub A\isactrlsub D\isactrlsub {\isacharunderscore}{\kern0pt}\isactrlsub M\isactrlsub o\isactrlsub d\isactrlsub e\isactrlsub l{\isasymN}{\isasymA}{\isasymM}{\isasymE}{\isasymS}{\isasymP}{\isasymA}{\isasymC}{\isasymE}{\isasymS}{\isacharunderscore}{\kern0pt}at{\isacharunderscore}{\kern0pt}pre\ {\isacharcolon}{\kern0pt}{\isacharcolon}{\kern0pt}\ {\isachardoublequoteopen}CAD{\isacharunderscore}{\kern0pt}Model\ {\isasymRightarrow}\ Set{\isacharunderscore}{\kern0pt}Namespace{\isachardoublequoteclose}\isanewline}%
\SNIP{definition:dotCAD-Model-----------at-pre-1}{%
\ \ \ \ \ \ \ \ \ \ \ \ \ \ {\isacharparenleft}{\kern0pt}{\isachardoublequoteopen}{\isacharparenleft}{\kern0pt}{\isadigit{1}}{\isacharparenleft}{\kern0pt}{\isacharunderscore}{\kern0pt}{\isacharparenright}{\kern0pt}{\isachardot}{\kern0pt}namespaces{\isacharat}{\kern0pt}pre{\isacharparenright}{\kern0pt}{\isachardoublequoteclose}\ {\isadigit{5}}{\isadigit{0}}{\isacharparenright}{\kern0pt}\ \isakeywordTWO{where}\isanewline}%
\SNIP{definition:dotCAD-Model-----------at-pre-2}{%
\ \ {\isachardoublequoteopen}{\isacharparenleft}{\kern0pt}X{\isacharparenright}{\kern0pt}{\isachardot}{\kern0pt}namespaces{\isacharat}{\kern0pt}pre\ {\isasymequiv}\ eval{\isacharunderscore}{\kern0pt}extract\ X\isanewline}%
\SNIP{definition:dotCAD-Model-----------at-pre-3}{%
\ \ \ \ \ \ \ \ \ \ \ \ \ \ \ \ \ \ \ \ \ \ \ \ {\isacharparenleft}{\kern0pt}deref{\isacharunderscore}{\kern0pt}oid\isactrlsub C\isactrlsub A\isactrlsub D\isactrlsub {\isacharunderscore}{\kern0pt}\isactrlsub M\isactrlsub o\isactrlsub d\isactrlsub e\isactrlsub l\ pre\isactrlsub s\isactrlsub t\isactrlsub a\isactrlsub t\isactrlsub e\isanewline}%
\SNIP{definition:dotCAD-Model-----------at-pre-4}{%
\ \ \ \ \ \ \ \ \ \ \ \ \ \ \ \ \ \ \ \ \ \ \ \ \ \ {\isacharparenleft}{\kern0pt}deref{\isacharunderscore}{\kern0pt}assocs\isactrlsub {\isadigit{2}}{\isasymN}{\isasymA}{\isasymM}{\isasymE}{\isasymS}{\isasymP}{\isasymA}{\isasymC}{\isasymE}{\isasymS}\ pre\isactrlsub s\isactrlsub t\isactrlsub a\isactrlsub t\isactrlsub e\isanewline}%
\SNIP{definition:dotCAD-Model-----------at-pre-5}{%
\ \ \ \ \ \ \ \ \ \ \ \ \ \ \ \ \ \ \ \ \ \ \ \ \ \ \ \ {\isacharparenleft}{\kern0pt}select\isactrlsub C\isactrlsub A\isactrlsub D\isactrlsub {\isacharunderscore}{\kern0pt}\isactrlsub M\isactrlsub o\isactrlsub d\isactrlsub e\isactrlsub l{\isasymN}{\isasymA}{\isasymM}{\isasymE}{\isasymS}{\isasymP}{\isasymA}{\isasymC}{\isasymE}{\isasymS}\isanewline}%
\SNIP{definition:dotCAD-Model-----------at-pre-6}{%
\ \ \ \ \ \ \ \ \ \ \ \ \ \ \ \ \ \ \ \ \ \ \ \ \ \ \ \ \ \ {\isacharparenleft}{\kern0pt}deref{\isacharunderscore}{\kern0pt}oid\isactrlsub N\isactrlsub a\isactrlsub m\isactrlsub e\isactrlsub s\isactrlsub p\isactrlsub a\isactrlsub c\isactrlsub e\ pre\isactrlsub s\isactrlsub t\isactrlsub a\isactrlsub t\isactrlsub e{\isacharparenright}{\kern0pt}{\isacharparenright}{\kern0pt}{\isacharparenright}{\kern0pt}{\isacharparenright}{\kern0pt}{\isachardoublequoteclose}}%
\SNIP{definition:dotBrakeSystem------------------0}{%
\setisabellecontext{Brake{\isacharunderscore}{\kern0pt}System}%
\isakeywordONE{definition}\isamarkupfalse%
\ dot\isactrlsub B\isactrlsub r\isactrlsub a\isactrlsub k\isactrlsub e\isactrlsub S\isactrlsub y\isactrlsub s\isactrlsub t\isactrlsub e\isactrlsub m{\isasymS}{\isasymP}{\isasymE}{\isasymC}{\isasymI}{\isasymF}{\isasymI}{\isasymC}{\isasymA}{\isasymT}{\isasymI}{\isasymO}{\isasymN}{\isasymT}{\isasymY}{\isasymP}{\isasymE}\ {\isacharcolon}{\kern0pt}{\isacharcolon}{\kern0pt}\ {\isachardoublequoteopen}BrakeSystem\ {\isasymRightarrow}\ String{\isachardoublequoteclose}\isanewline}%
\SNIP{definition:dotBrakeSystem------------------1}{%
\ \ \ \ \ \ \ \ \ \ \ \ \ \ {\isacharparenleft}{\kern0pt}{\isachardoublequoteopen}{\isacharparenleft}{\kern0pt}{\isadigit{1}}{\isacharparenleft}{\kern0pt}{\isacharunderscore}{\kern0pt}{\isacharparenright}{\kern0pt}{\isachardot}{\kern0pt}specificationType\isactrlsub B\isactrlsub r\isactrlsub a\isactrlsub k\isactrlsub e\isactrlsub S\isactrlsub y\isactrlsub s\isactrlsub t\isactrlsub e\isactrlsub m{\isacharparenright}{\kern0pt}{\isachardoublequoteclose}\ {\isadigit{5}}{\isadigit{0}}{\isacharparenright}{\kern0pt}\ \isakeywordTWO{where}\isanewline}%
\SNIP{definition:dotBrakeSystem------------------2}{%
\ \ {\isachardoublequoteopen}{\isacharparenleft}{\kern0pt}X{\isacharparenright}{\kern0pt}{\isachardot}{\kern0pt}specificationType\isactrlsub B\isactrlsub r\isactrlsub a\isactrlsub k\isactrlsub e\isactrlsub S\isactrlsub y\isactrlsub s\isactrlsub t\isactrlsub e\isactrlsub m\ {\isasymequiv}\ eval{\isacharunderscore}{\kern0pt}extract\ X\isanewline}%
\SNIP{definition:dotBrakeSystem------------------3}{%
\ \ \ \ \ \ \ \ \ \ \ \ \ \ \ \ \ \ \ \ \ \ \ \ {\isacharparenleft}{\kern0pt}deref{\isacharunderscore}{\kern0pt}oid\isactrlsub B\isactrlsub r\isactrlsub a\isactrlsub k\isactrlsub e\isactrlsub S\isactrlsub y\isactrlsub s\isactrlsub t\isactrlsub e\isactrlsub m\ post\isactrlsub s\isactrlsub t\isactrlsub a\isactrlsub t\isactrlsub e\isanewline}%
\SNIP{definition:dotBrakeSystem------------------4}{%
\ \ \ \ \ \ \ \ \ \ \ \ \ \ \ \ \ \ \ \ \ \ \ \ \ \ {\isacharparenleft}{\kern0pt}select\isactrlsub B\isactrlsub r\isactrlsub a\isactrlsub k\isactrlsub e\isactrlsub S\isactrlsub y\isactrlsub s\isactrlsub t\isactrlsub e\isactrlsub m{\isasymS}{\isasymP}{\isasymE}{\isasymC}{\isasymI}{\isasymF}{\isasymI}{\isasymC}{\isasymA}{\isasymT}{\isasymI}{\isasymO}{\isasymN}{\isasymT}{\isasymY}{\isasymP}{\isasymE}\ reconst\isactrlsub {\isasymT}\isactrlsub {\isacharunderscore}{\kern0pt}\isactrlsub b\isactrlsub a\isactrlsub s\isactrlsub e{\isacharparenright}{\kern0pt}{\isacharparenright}{\kern0pt}{\isachardoublequoteclose}}%
\SNIP{definition:dotBrakeSystem-------------0}{%
\setisabellecontext{Brake{\isacharunderscore}{\kern0pt}System}%
\isakeywordONE{definition}\isamarkupfalse%
\ dot\isactrlsub B\isactrlsub r\isactrlsub a\isactrlsub k\isactrlsub e\isactrlsub S\isactrlsub y\isactrlsub s\isactrlsub t\isactrlsub e\isactrlsub m{\isasymI}{\isasymN}{\isasymS}{\isasymT}{\isasymA}{\isasymN}{\isasymC}{\isasymE}{\isasymN}{\isasymA}{\isasymM}{\isasymE}\ {\isacharcolon}{\kern0pt}{\isacharcolon}{\kern0pt}\ {\isachardoublequoteopen}BrakeSystem\ {\isasymRightarrow}\ String{\isachardoublequoteclose}\isanewline}%
\SNIP{definition:dotBrakeSystem-------------1}{%
\ \ \ \ \ \ \ \ \ \ \ \ \ \ {\isacharparenleft}{\kern0pt}{\isachardoublequoteopen}{\isacharparenleft}{\kern0pt}{\isadigit{1}}{\isacharparenleft}{\kern0pt}{\isacharunderscore}{\kern0pt}{\isacharparenright}{\kern0pt}{\isachardot}{\kern0pt}instanceName\isactrlsub B\isactrlsub r\isactrlsub a\isactrlsub k\isactrlsub e\isactrlsub S\isactrlsub y\isactrlsub s\isactrlsub t\isactrlsub e\isactrlsub m{\isacharparenright}{\kern0pt}{\isachardoublequoteclose}\ {\isadigit{5}}{\isadigit{0}}{\isacharparenright}{\kern0pt}\ \isakeywordTWO{where}\isanewline}%
\SNIP{definition:dotBrakeSystem-------------2}{%
\ \ {\isachardoublequoteopen}{\isacharparenleft}{\kern0pt}X{\isacharparenright}{\kern0pt}{\isachardot}{\kern0pt}instanceName\isactrlsub B\isactrlsub r\isactrlsub a\isactrlsub k\isactrlsub e\isactrlsub S\isactrlsub y\isactrlsub s\isactrlsub t\isactrlsub e\isactrlsub m\ {\isasymequiv}\ eval{\isacharunderscore}{\kern0pt}extract\ X\isanewline}%
\SNIP{definition:dotBrakeSystem-------------3}{%
\ \ \ \ \ \ \ \ \ \ \ \ \ \ \ \ \ \ \ \ \ \ \ \ {\isacharparenleft}{\kern0pt}deref{\isacharunderscore}{\kern0pt}oid\isactrlsub B\isactrlsub r\isactrlsub a\isactrlsub k\isactrlsub e\isactrlsub S\isactrlsub y\isactrlsub s\isactrlsub t\isactrlsub e\isactrlsub m\ post\isactrlsub s\isactrlsub t\isactrlsub a\isactrlsub t\isactrlsub e\isanewline}%
\SNIP{definition:dotBrakeSystem-------------4}{%
\ \ \ \ \ \ \ \ \ \ \ \ \ \ \ \ \ \ \ \ \ \ \ \ \ \ {\isacharparenleft}{\kern0pt}select\isactrlsub B\isactrlsub r\isactrlsub a\isactrlsub k\isactrlsub e\isactrlsub S\isactrlsub y\isactrlsub s\isactrlsub t\isactrlsub e\isactrlsub m{\isasymI}{\isasymN}{\isasymS}{\isasymT}{\isasymA}{\isasymN}{\isasymC}{\isasymE}{\isasymN}{\isasymA}{\isasymM}{\isasymE}\ reconst\isactrlsub {\isasymT}\isactrlsub {\isacharunderscore}{\kern0pt}\isactrlsub b\isactrlsub a\isactrlsub s\isactrlsub e{\isacharparenright}{\kern0pt}{\isacharparenright}{\kern0pt}{\isachardoublequoteclose}}%
\SNIP{definition:deref-assocs2----------------0}{%
\setisabellecontext{Brake{\isacharunderscore}{\kern0pt}System}%
\isakeywordONE{definition}\isamarkupfalse%
\ deref{\isacharunderscore}{\kern0pt}assocs\isactrlsub {\isadigit{2}}{\isasymB}{\isasymR}{\isasymA}{\isasymK}{\isasymE}{\isasymC}{\isasymO}{\isasymM}{\isasymP}{\isasymO}{\isasymN}{\isasymE}{\isasymN}{\isasymT}{\isasymS}\ {\isacharcolon}{\kern0pt}{\isacharcolon}{\kern0pt}\ {\isachardoublequoteopen}{\isacharparenleft}{\kern0pt}{\isacharparenleft}{\kern0pt}{\isasymAA}{\isacharcomma}{\kern0pt}\ {\isasymAA}\ state{\isacharparenright}{\kern0pt}\ val{\isacharparenright}{\kern0pt}\ {\isasymRightarrow}\isanewline}%
\SNIP{definition:deref-assocs2----------------1}{%
\ \ \ \ \ \ \ \ \ \ \ \ \ \ \ \ \ \ \ \ \ \ \ \ \ \ \ \ \ \ \ \ \ \ \ \ \ \ \ \ \ \ \ \ \ \ \ \ \ \ \ \ {\isacharparenleft}{\kern0pt}oid\ list\ {\isasymRightarrow}\ {\isacharparenleft}{\kern0pt}{\isasymAA}{\isacharcomma}{\kern0pt}\ {\isacharprime}{\kern0pt}a{\isacharcolon}{\kern0pt}{\isacharcolon}{\kern0pt}null{\isacharparenright}{\kern0pt}\ val{\isacharparenright}{\kern0pt}\ {\isasymRightarrow}\isanewline}%
\SNIP{definition:deref-assocs2----------------2}{%
\ \ \ \ \ \ \ \ \ \ \ \ \ \ \ \ \ \ \ \ \ \ \ \ \ \ \ \ \ \ \ \ \ \ \ \ \ \ \ \ \ \ \ \ \ \ \ \ \ \ \ \ {\isasymT}\isactrlsub B\isactrlsub r\isactrlsub a\isactrlsub k\isactrlsub e\isactrlsub S\isactrlsub y\isactrlsub s\isactrlsub t\isactrlsub e\isactrlsub m\ {\isasymRightarrow}\ {\isacharparenleft}{\kern0pt}{\isasymAA}{\isacharcomma}{\kern0pt}\ {\isacharprime}{\kern0pt}a{\isacharparenright}{\kern0pt}\ val{\isachardoublequoteclose}\ \isakeywordTWO{where}\isanewline}%
\SNIP{definition:deref-assocs2----------------3}{%
\ \ {\isachardoublequoteopen}deref{\isacharunderscore}{\kern0pt}assocs\isactrlsub {\isadigit{2}}{\isasymB}{\isasymR}{\isasymA}{\isasymK}{\isasymE}{\isasymC}{\isasymO}{\isasymM}{\isasymP}{\isasymO}{\isasymN}{\isasymE}{\isasymN}{\isasymT}{\isasymS}\ fst\isactrlsub s\isactrlsub n\isactrlsub d\ f\ {\isasymequiv}\ {\isacharparenleft}{\kern0pt}{\isasymlambda}\ mk\isactrlsub B\isactrlsub r\isactrlsub a\isactrlsub k\isactrlsub e\isactrlsub S\isactrlsub y\isactrlsub s\isactrlsub t\isactrlsub e\isactrlsub m\ {\isacharparenleft}{\kern0pt}oid{\isacharcolon}{\kern0pt}{\isacharcolon}{\kern0pt}oid{\isacharparenright}{\kern0pt}\isanewline}%
\SNIP{definition:deref-assocs2----------------4}{%
\ \ \ \ \ \ \ \ \ \ {\isacharparenleft}{\kern0pt}{\isacharunderscore}{\kern0pt}{\isacharcolon}{\kern0pt}{\isacharcolon}{\kern0pt}{\isasymlangle}string{\isasymrangle}\isactrlsub {\isasymbottom}{\isacharparenright}{\kern0pt}\ {\isacharparenleft}{\kern0pt}{\isacharunderscore}{\kern0pt}{\isacharcolon}{\kern0pt}{\isacharcolon}{\kern0pt}{\isasymlangle}string{\isasymrangle}\isactrlsub {\isasymbottom}{\isacharparenright}{\kern0pt}\ {\isasymRightarrow}\isanewline}%
\SNIP{definition:deref-assocs2----------------5}{%
\ \ \ \ \ \ deref{\isacharunderscore}{\kern0pt}assocs\ fst\isactrlsub s\isactrlsub n\isactrlsub d\ switch\isactrlsub {\isadigit{2}}{\isacharunderscore}{\kern0pt}{\isadigit{1}}\ oid\isactrlsub B\isactrlsub r\isactrlsub a\isactrlsub k\isactrlsub e\isactrlsub S\isactrlsub y\isactrlsub s\isactrlsub t\isactrlsub e\isactrlsub m{\isasymB}{\isasymR}{\isasymA}{\isasymK}{\isasymE}{\isasymC}{\isasymO}{\isasymM}{\isasymP}{\isasymO}{\isasymN}{\isasymE}{\isasymN}{\isasymT}{\isasymS}\ f\ oid{\isacharparenright}{\kern0pt}{\isachardoublequoteclose}}%
\SNIP{text:fb0e04-0}{%
\setisabellecontext{Brake{\isacharunderscore}{\kern0pt}System}%
Accessor for BrakeSystem's association to BrakeComponent\isamarkuptrue%
}%
\SNIP{definition:dotBrakeSystem----------------0}{%
\setisabellecontext{Brake{\isacharunderscore}{\kern0pt}System}%
\isakeywordONE{definition}\isamarkupfalse%
\ dot\isactrlsub B\isactrlsub r\isactrlsub a\isactrlsub k\isactrlsub e\isactrlsub S\isactrlsub y\isactrlsub s\isactrlsub t\isactrlsub e\isactrlsub m{\isasymB}{\isasymR}{\isasymA}{\isasymK}{\isasymE}{\isasymC}{\isasymO}{\isasymM}{\isasymP}{\isasymO}{\isasymN}{\isasymE}{\isasymN}{\isasymT}{\isasymS}\ {\isacharcolon}{\kern0pt}{\isacharcolon}{\kern0pt}\isanewline}%
\SNIP{definition:dotBrakeSystem----------------1}{%
\ \ {\isachardoublequoteopen}BrakeSystem\ {\isasymRightarrow}\ Set{\isacharunderscore}{\kern0pt}BrakeComponent{\isachardoublequoteclose}\isanewline}%
\SNIP{definition:dotBrakeSystem----------------2}{%
\ \ \ \ \ \ \ \ \ \ \ \ \ \ {\isacharparenleft}{\kern0pt}{\isachardoublequoteopen}{\isacharparenleft}{\kern0pt}{\isadigit{1}}{\isacharparenleft}{\kern0pt}{\isacharunderscore}{\kern0pt}{\isacharparenright}{\kern0pt}{\isachardot}{\kern0pt}brakeComponents{\isacharparenright}{\kern0pt}{\isachardoublequoteclose}\ {\isadigit{5}}{\isadigit{0}}{\isacharparenright}{\kern0pt}\ \isakeywordTWO{where}\isanewline}%
\SNIP{definition:dotBrakeSystem----------------3}{%
\ \ {\isachardoublequoteopen}{\isacharparenleft}{\kern0pt}X{\isacharparenright}{\kern0pt}{\isachardot}{\kern0pt}brakeComponents\ {\isasymequiv}\ eval{\isacharunderscore}{\kern0pt}extract\ X\isanewline}%
\SNIP{definition:dotBrakeSystem----------------4}{%
\ \ \ \ \ \ \ \ \ \ \ \ \ \ \ \ \ \ \ \ {\isacharparenleft}{\kern0pt}deref{\isacharunderscore}{\kern0pt}oid\isactrlsub B\isactrlsub r\isactrlsub a\isactrlsub k\isactrlsub e\isactrlsub S\isactrlsub y\isactrlsub s\isactrlsub t\isactrlsub e\isactrlsub m\ post\isactrlsub s\isactrlsub t\isactrlsub a\isactrlsub t\isactrlsub e\isanewline}%
\SNIP{definition:dotBrakeSystem----------------5}{%
\ \ \ \ \ \ \ \ \ \ \ \ \ \ \ \ \ \ \ \ \ \ {\isacharparenleft}{\kern0pt}deref{\isacharunderscore}{\kern0pt}assocs\isactrlsub {\isadigit{2}}{\isasymB}{\isasymR}{\isasymA}{\isasymK}{\isasymE}{\isasymC}{\isasymO}{\isasymM}{\isasymP}{\isasymO}{\isasymN}{\isasymE}{\isasymN}{\isasymT}{\isasymS}\ post\isactrlsub s\isactrlsub t\isactrlsub a\isactrlsub t\isactrlsub e\isanewline}%
\SNIP{definition:dotBrakeSystem----------------6}{%
\ \ \ \ \ \ \ \ \ \ \ \ \ \ \ \ \ \ \ \ \ \ \ \ {\isacharparenleft}{\kern0pt}select\isactrlsub B\isactrlsub r\isactrlsub a\isactrlsub k\isactrlsub e\isactrlsub S\isactrlsub y\isactrlsub s\isactrlsub t\isactrlsub e\isactrlsub m{\isasymB}{\isasymR}{\isasymA}{\isasymK}{\isasymE}{\isasymC}{\isasymO}{\isasymM}{\isasymP}{\isasymO}{\isasymN}{\isasymE}{\isasymN}{\isasymT}{\isasymS}\isanewline}%
\SNIP{definition:dotBrakeSystem----------------7}{%
\ \ \ \ \ \ \ \ \ \ \ \ \ \ \ \ \ \ \ \ \ \ \ \ \ \ {\isacharparenleft}{\kern0pt}deref{\isacharunderscore}{\kern0pt}oid\isactrlsub B\isactrlsub r\isactrlsub a\isactrlsub k\isactrlsub e\isactrlsub C\isactrlsub o\isactrlsub m\isactrlsub p\isactrlsub o\isactrlsub n\isactrlsub e\isactrlsub n\isactrlsub t\ post\isactrlsub s\isactrlsub t\isactrlsub a\isactrlsub t\isactrlsub e{\isacharparenright}{\kern0pt}{\isacharparenright}{\kern0pt}{\isacharparenright}{\kern0pt}{\isacharparenright}{\kern0pt}{\isachardoublequoteclose}}%
\SNIP{definition:dotBrakeSystem------------------at-pre-0}{%
\setisabellecontext{Brake{\isacharunderscore}{\kern0pt}System}%
\isakeywordONE{definition}\isamarkupfalse%
\ dot\isactrlsub B\isactrlsub r\isactrlsub a\isactrlsub k\isactrlsub e\isactrlsub S\isactrlsub y\isactrlsub s\isactrlsub t\isactrlsub e\isactrlsub m{\isasymS}{\isasymP}{\isasymE}{\isasymC}{\isasymI}{\isasymF}{\isasymI}{\isasymC}{\isasymA}{\isasymT}{\isasymI}{\isasymO}{\isasymN}{\isasymT}{\isasymY}{\isasymP}{\isasymE}{\isacharunderscore}{\kern0pt}at{\isacharunderscore}{\kern0pt}pre\ {\isacharcolon}{\kern0pt}{\isacharcolon}{\kern0pt}\isanewline}%
\SNIP{definition:dotBrakeSystem------------------at-pre-1}{%
\ \ {\isachardoublequoteopen}BrakeSystem\ {\isasymRightarrow}\ String{\isachardoublequoteclose}\isanewline}%
\SNIP{definition:dotBrakeSystem------------------at-pre-2}{%
\ \ \ \ \ \ \ \ \ \ \ \ \ \ {\isacharparenleft}{\kern0pt}{\isachardoublequoteopen}{\isacharparenleft}{\kern0pt}{\isadigit{1}}{\isacharparenleft}{\kern0pt}{\isacharunderscore}{\kern0pt}{\isacharparenright}{\kern0pt}{\isachardot}{\kern0pt}specificationType\isactrlsub B\isactrlsub r\isactrlsub a\isactrlsub k\isactrlsub e\isactrlsub S\isactrlsub y\isactrlsub s\isactrlsub t\isactrlsub e\isactrlsub m{\isacharat}{\kern0pt}pre{\isacharparenright}{\kern0pt}{\isachardoublequoteclose}\ {\isadigit{5}}{\isadigit{0}}{\isacharparenright}{\kern0pt}\ \isakeywordTWO{where}\isanewline}%
\SNIP{definition:dotBrakeSystem------------------at-pre-3}{%
\ \ {\isachardoublequoteopen}{\isacharparenleft}{\kern0pt}X{\isacharparenright}{\kern0pt}{\isachardot}{\kern0pt}specificationType\isactrlsub B\isactrlsub r\isactrlsub a\isactrlsub k\isactrlsub e\isactrlsub S\isactrlsub y\isactrlsub s\isactrlsub t\isactrlsub e\isactrlsub m{\isacharat}{\kern0pt}pre\ {\isasymequiv}\ eval{\isacharunderscore}{\kern0pt}extract\ X\isanewline}%
\SNIP{definition:dotBrakeSystem------------------at-pre-4}{%
\ \ \ \ \ \ \ \ \ \ \ \ \ \ \ \ \ \ \ \ \ \ \ \ {\isacharparenleft}{\kern0pt}deref{\isacharunderscore}{\kern0pt}oid\isactrlsub B\isactrlsub r\isactrlsub a\isactrlsub k\isactrlsub e\isactrlsub S\isactrlsub y\isactrlsub s\isactrlsub t\isactrlsub e\isactrlsub m\ pre\isactrlsub s\isactrlsub t\isactrlsub a\isactrlsub t\isactrlsub e\isanewline}%
\SNIP{definition:dotBrakeSystem------------------at-pre-5}{%
\ \ \ \ \ \ \ \ \ \ \ \ \ \ \ \ \ \ \ \ \ \ \ \ \ \ {\isacharparenleft}{\kern0pt}select\isactrlsub B\isactrlsub r\isactrlsub a\isactrlsub k\isactrlsub e\isactrlsub S\isactrlsub y\isactrlsub s\isactrlsub t\isactrlsub e\isactrlsub m{\isasymS}{\isasymP}{\isasymE}{\isasymC}{\isasymI}{\isasymF}{\isasymI}{\isasymC}{\isasymA}{\isasymT}{\isasymI}{\isasymO}{\isasymN}{\isasymT}{\isasymY}{\isasymP}{\isasymE}\ reconst\isactrlsub {\isasymT}\isactrlsub {\isacharunderscore}{\kern0pt}\isactrlsub b\isactrlsub a\isactrlsub s\isactrlsub e{\isacharparenright}{\kern0pt}{\isacharparenright}{\kern0pt}{\isachardoublequoteclose}}%
\SNIP{definition:dotBrakeSystem-------------at-pre-0}{%
\setisabellecontext{Brake{\isacharunderscore}{\kern0pt}System}%
\isakeywordONE{definition}\isamarkupfalse%
\ dot\isactrlsub B\isactrlsub r\isactrlsub a\isactrlsub k\isactrlsub e\isactrlsub S\isactrlsub y\isactrlsub s\isactrlsub t\isactrlsub e\isactrlsub m{\isasymI}{\isasymN}{\isasymS}{\isasymT}{\isasymA}{\isasymN}{\isasymC}{\isasymE}{\isasymN}{\isasymA}{\isasymM}{\isasymE}{\isacharunderscore}{\kern0pt}at{\isacharunderscore}{\kern0pt}pre\ {\isacharcolon}{\kern0pt}{\isacharcolon}{\kern0pt}\ {\isachardoublequoteopen}BrakeSystem\ {\isasymRightarrow}\ String{\isachardoublequoteclose}\isanewline}%
\SNIP{definition:dotBrakeSystem-------------at-pre-1}{%
\ \ \ \ \ \ \ \ \ \ \ \ \ \ {\isacharparenleft}{\kern0pt}{\isachardoublequoteopen}{\isacharparenleft}{\kern0pt}{\isadigit{1}}{\isacharparenleft}{\kern0pt}{\isacharunderscore}{\kern0pt}{\isacharparenright}{\kern0pt}{\isachardot}{\kern0pt}instanceName\isactrlsub B\isactrlsub r\isactrlsub a\isactrlsub k\isactrlsub e\isactrlsub S\isactrlsub y\isactrlsub s\isactrlsub t\isactrlsub e\isactrlsub m{\isacharat}{\kern0pt}pre{\isacharparenright}{\kern0pt}{\isachardoublequoteclose}\ {\isadigit{5}}{\isadigit{0}}{\isacharparenright}{\kern0pt}\ \isakeywordTWO{where}\isanewline}%
\SNIP{definition:dotBrakeSystem-------------at-pre-2}{%
\ \ {\isachardoublequoteopen}{\isacharparenleft}{\kern0pt}X{\isacharparenright}{\kern0pt}{\isachardot}{\kern0pt}instanceName\isactrlsub B\isactrlsub r\isactrlsub a\isactrlsub k\isactrlsub e\isactrlsub S\isactrlsub y\isactrlsub s\isactrlsub t\isactrlsub e\isactrlsub m{\isacharat}{\kern0pt}pre\ {\isasymequiv}\ eval{\isacharunderscore}{\kern0pt}extract\ X\isanewline}%
\SNIP{definition:dotBrakeSystem-------------at-pre-3}{%
\ \ \ \ \ \ \ \ \ \ \ \ \ \ \ \ \ \ \ \ \ \ \ \ {\isacharparenleft}{\kern0pt}deref{\isacharunderscore}{\kern0pt}oid\isactrlsub B\isactrlsub r\isactrlsub a\isactrlsub k\isactrlsub e\isactrlsub S\isactrlsub y\isactrlsub s\isactrlsub t\isactrlsub e\isactrlsub m\ pre\isactrlsub s\isactrlsub t\isactrlsub a\isactrlsub t\isactrlsub e\isanewline}%
\SNIP{definition:dotBrakeSystem-------------at-pre-4}{%
\ \ \ \ \ \ \ \ \ \ \ \ \ \ \ \ \ \ \ \ \ \ \ \ \ \ {\isacharparenleft}{\kern0pt}select\isactrlsub B\isactrlsub r\isactrlsub a\isactrlsub k\isactrlsub e\isactrlsub S\isactrlsub y\isactrlsub s\isactrlsub t\isactrlsub e\isactrlsub m{\isasymI}{\isasymN}{\isasymS}{\isasymT}{\isasymA}{\isasymN}{\isasymC}{\isasymE}{\isasymN}{\isasymA}{\isasymM}{\isasymE}\ reconst\isactrlsub {\isasymT}\isactrlsub {\isacharunderscore}{\kern0pt}\isactrlsub b\isactrlsub a\isactrlsub s\isactrlsub e{\isacharparenright}{\kern0pt}{\isacharparenright}{\kern0pt}{\isachardoublequoteclose}}%
\SNIP{definition:dotBrakeSystem----------------at-pre-0}{%
\setisabellecontext{Brake{\isacharunderscore}{\kern0pt}System}%
\isakeywordONE{definition}\isamarkupfalse%
\ dot\isactrlsub B\isactrlsub r\isactrlsub a\isactrlsub k\isactrlsub e\isactrlsub S\isactrlsub y\isactrlsub s\isactrlsub t\isactrlsub e\isactrlsub m{\isasymB}{\isasymR}{\isasymA}{\isasymK}{\isasymE}{\isasymC}{\isasymO}{\isasymM}{\isasymP}{\isasymO}{\isasymN}{\isasymE}{\isasymN}{\isasymT}{\isasymS}{\isacharunderscore}{\kern0pt}at{\isacharunderscore}{\kern0pt}pre\ {\isacharcolon}{\kern0pt}{\isacharcolon}{\kern0pt}\isanewline}%
\SNIP{definition:dotBrakeSystem----------------at-pre-1}{%
\ \ {\isachardoublequoteopen}BrakeSystem\ {\isasymRightarrow}\ Set{\isacharunderscore}{\kern0pt}BrakeComponent{\isachardoublequoteclose}\isanewline}%
\SNIP{definition:dotBrakeSystem----------------at-pre-2}{%
\ \ \ \ \ \ \ \ \ \ \ \ \ \ {\isacharparenleft}{\kern0pt}{\isachardoublequoteopen}{\isacharparenleft}{\kern0pt}{\isadigit{1}}{\isacharparenleft}{\kern0pt}{\isacharunderscore}{\kern0pt}{\isacharparenright}{\kern0pt}{\isachardot}{\kern0pt}brakeComponents{\isacharat}{\kern0pt}pre{\isacharparenright}{\kern0pt}{\isachardoublequoteclose}\ {\isadigit{5}}{\isadigit{0}}{\isacharparenright}{\kern0pt}\ \isakeywordTWO{where}\isanewline}%
\SNIP{definition:dotBrakeSystem----------------at-pre-3}{%
\ \ {\isachardoublequoteopen}{\isacharparenleft}{\kern0pt}X{\isacharparenright}{\kern0pt}{\isachardot}{\kern0pt}brakeComponents{\isacharat}{\kern0pt}pre\ {\isasymequiv}\ eval{\isacharunderscore}{\kern0pt}extract\ X\isanewline}%
\SNIP{definition:dotBrakeSystem----------------at-pre-4}{%
\ \ \ \ \ \ \ \ \ \ \ \ \ \ \ \ \ \ \ \ \ \ \ {\isacharparenleft}{\kern0pt}deref{\isacharunderscore}{\kern0pt}oid\isactrlsub B\isactrlsub r\isactrlsub a\isactrlsub k\isactrlsub e\isactrlsub S\isactrlsub y\isactrlsub s\isactrlsub t\isactrlsub e\isactrlsub m\ pre\isactrlsub s\isactrlsub t\isactrlsub a\isactrlsub t\isactrlsub e\isanewline}%
\SNIP{definition:dotBrakeSystem----------------at-pre-5}{%
\ \ \ \ \ \ \ \ \ \ \ \ \ \ \ \ \ \ \ \ \ \ \ \ \ {\isacharparenleft}{\kern0pt}deref{\isacharunderscore}{\kern0pt}assocs\isactrlsub {\isadigit{2}}{\isasymB}{\isasymR}{\isasymA}{\isasymK}{\isasymE}{\isasymC}{\isasymO}{\isasymM}{\isasymP}{\isasymO}{\isasymN}{\isasymE}{\isasymN}{\isasymT}{\isasymS}\ pre\isactrlsub s\isactrlsub t\isactrlsub a\isactrlsub t\isactrlsub e\isanewline}%
\SNIP{definition:dotBrakeSystem----------------at-pre-6}{%
\ \ \ \ \ \ \ \ \ \ \ \ \ \ \ \ \ \ \ \ \ \ \ \ \ \ \ {\isacharparenleft}{\kern0pt}select\isactrlsub B\isactrlsub r\isactrlsub a\isactrlsub k\isactrlsub e\isactrlsub S\isactrlsub y\isactrlsub s\isactrlsub t\isactrlsub e\isactrlsub m{\isasymB}{\isasymR}{\isasymA}{\isasymK}{\isasymE}{\isasymC}{\isasymO}{\isasymM}{\isasymP}{\isasymO}{\isasymN}{\isasymE}{\isasymN}{\isasymT}{\isasymS}\isanewline}%
\SNIP{definition:dotBrakeSystem----------------at-pre-7}{%
\ \ \ \ \ \ \ \ \ \ \ \ \ \ \ \ \ \ \ \ \ \ \ \ \ \ \ \ \ {\isacharparenleft}{\kern0pt}deref{\isacharunderscore}{\kern0pt}oid\isactrlsub B\isactrlsub r\isactrlsub a\isactrlsub k\isactrlsub e\isactrlsub C\isactrlsub o\isactrlsub m\isactrlsub p\isactrlsub o\isactrlsub n\isactrlsub e\isactrlsub n\isactrlsub t\ pre\isactrlsub s\isactrlsub t\isactrlsub a\isactrlsub t\isactrlsub e{\isacharparenright}{\kern0pt}{\isacharparenright}{\kern0pt}{\isacharparenright}{\kern0pt}{\isacharparenright}{\kern0pt}{\isachardoublequoteclose}}%
\SNIP{lemmas:dot-accessor-0}{%
\setisabellecontext{Brake{\isacharunderscore}{\kern0pt}System}%
\isakeywordONE{lemmas}\isamarkupfalse%
\ dot{\isacharunderscore}{\kern0pt}accessor\ {\isacharequal}{\kern0pt}\isanewline}%
\SNIP{lemmas:dot-accessor-1}{%
\ \ dot\isactrlsub B\isactrlsub r\isactrlsub a\isactrlsub k\isactrlsub e\isactrlsub C\isactrlsub o\isactrlsub m\isactrlsub p\isactrlsub o\isactrlsub n\isactrlsub e\isactrlsub n\isactrlsub t{\isasymS}{\isasymP}{\isasymE}{\isasymC}{\isasymI}{\isasymF}{\isasymI}{\isasymC}{\isasymA}{\isasymT}{\isasymI}{\isasymO}{\isasymN}{\isasymT}{\isasymY}{\isasymP}{\isasymE}{\isacharunderscore}{\kern0pt}def\ dot\isactrlsub B\isactrlsub r\isactrlsub a\isactrlsub k\isactrlsub e\isactrlsub C\isactrlsub o\isactrlsub m\isactrlsub p\isactrlsub o\isactrlsub n\isactrlsub e\isactrlsub n\isactrlsub t{\isasymS}{\isasymP}{\isasymE}{\isasymC}{\isasymI}{\isasymF}{\isasymI}{\isasymC}{\isasymA}{\isasymT}{\isasymI}{\isasymO}{\isasymN}{\isasymT}{\isasymY}{\isasymP}{\isasymE}{\isacharunderscore}{\kern0pt}at{\isacharunderscore}{\kern0pt}pre{\isacharunderscore}{\kern0pt}def\isanewline}%
\SNIP{lemmas:dot-accessor-2}{%
\ \ dot\isactrlsub B\isactrlsub r\isactrlsub a\isactrlsub k\isactrlsub e\isactrlsub C\isactrlsub o\isactrlsub m\isactrlsub p\isactrlsub o\isactrlsub n\isactrlsub e\isactrlsub n\isactrlsub t{\isasymO}{\isasymE}{\isasymM}{\isacharunderscore}{\kern0pt}{\isasymN}{\isasymU}{\isasymM}{\isasymB}{\isasymE}{\isasymR}{\isacharunderscore}{\kern0pt}def\ dot\isactrlsub B\isactrlsub r\isactrlsub a\isactrlsub k\isactrlsub e\isactrlsub C\isactrlsub o\isactrlsub m\isactrlsub p\isactrlsub o\isactrlsub n\isactrlsub e\isactrlsub n\isactrlsub t{\isasymO}{\isasymE}{\isasymM}{\isacharunderscore}{\kern0pt}{\isasymN}{\isasymU}{\isasymM}{\isasymB}{\isasymE}{\isasymR}{\isacharunderscore}{\kern0pt}at{\isacharunderscore}{\kern0pt}pre{\isacharunderscore}{\kern0pt}def\isanewline}%
\SNIP{lemmas:dot-accessor-3}{%
\ \ dot\isactrlsub B\isactrlsub r\isactrlsub a\isactrlsub k\isactrlsub e\isactrlsub C\isactrlsub o\isactrlsub m\isactrlsub p\isactrlsub o\isactrlsub n\isactrlsub e\isactrlsub n\isactrlsub t{\isasymF}{\isasymI}{\isasymT}{\isasymT}{\isasymI}{\isasymN}{\isasymG}{\isasymP}{\isasymO}{\isasymS}{\isasymI}{\isasymT}{\isasymI}{\isasymO}{\isasymN}{\isacharunderscore}{\kern0pt}def\ dot\isactrlsub B\isactrlsub r\isactrlsub a\isactrlsub k\isactrlsub e\isactrlsub C\isactrlsub o\isactrlsub m\isactrlsub p\isactrlsub o\isactrlsub n\isactrlsub e\isactrlsub n\isactrlsub t{\isasymF}{\isasymI}{\isasymT}{\isasymT}{\isasymI}{\isasymN}{\isasymG}{\isasymP}{\isasymO}{\isasymS}{\isasymI}{\isasymT}{\isasymI}{\isasymO}{\isasymN}{\isacharunderscore}{\kern0pt}at{\isacharunderscore}{\kern0pt}pre{\isacharunderscore}{\kern0pt}def\isanewline}%
\SNIP{lemmas:dot-accessor-4}{%
\ \ dot\isactrlsub B\isactrlsub r\isactrlsub a\isactrlsub k\isactrlsub e\isactrlsub C\isactrlsub o\isactrlsub m\isactrlsub p\isactrlsub o\isactrlsub n\isactrlsub e\isactrlsub n\isactrlsub t{\isasymI}{\isasymD}{\isacharunderscore}{\kern0pt}def\ dot\isactrlsub B\isactrlsub r\isactrlsub a\isactrlsub k\isactrlsub e\isactrlsub C\isactrlsub o\isactrlsub m\isactrlsub p\isactrlsub o\isactrlsub n\isactrlsub e\isactrlsub n\isactrlsub t{\isasymI}{\isasymD}{\isacharunderscore}{\kern0pt}at{\isacharunderscore}{\kern0pt}pre{\isacharunderscore}{\kern0pt}def\isanewline}%
\SNIP{lemmas:dot-accessor-5}{%
\ \ dot\isactrlsub A\isactrlsub B\isactrlsub S\isactrlsub S\isactrlsub e\isactrlsub n\isactrlsub s\isactrlsub o\isactrlsub r{\isasymS}{\isasymP}{\isasymE}{\isasymC}{\isasymI}{\isasymF}{\isasymI}{\isasymC}{\isasymA}{\isasymT}{\isasymI}{\isasymO}{\isasymN}{\isasymT}{\isasymY}{\isasymP}{\isasymE}{\isacharunderscore}{\kern0pt}def\ dot\isactrlsub A\isactrlsub B\isactrlsub S\isactrlsub S\isactrlsub e\isactrlsub n\isactrlsub s\isactrlsub o\isactrlsub r{\isasymS}{\isasymP}{\isasymE}{\isasymC}{\isasymI}{\isasymF}{\isasymI}{\isasymC}{\isasymA}{\isasymT}{\isasymI}{\isasymO}{\isasymN}{\isasymT}{\isasymY}{\isasymP}{\isasymE}{\isacharunderscore}{\kern0pt}at{\isacharunderscore}{\kern0pt}pre{\isacharunderscore}{\kern0pt}def\isanewline}%
\SNIP{lemmas:dot-accessor-6}{%
\ \ dot\isactrlsub A\isactrlsub B\isactrlsub S\isactrlsub S\isactrlsub e\isactrlsub n\isactrlsub s\isactrlsub o\isactrlsub r{\isasymO}{\isasymE}{\isasymM}{\isacharunderscore}{\kern0pt}{\isasymN}{\isasymU}{\isasymM}{\isasymB}{\isasymE}{\isasymR}{\isacharunderscore}{\kern0pt}def\ dot\isactrlsub A\isactrlsub B\isactrlsub S\isactrlsub S\isactrlsub e\isactrlsub n\isactrlsub s\isactrlsub o\isactrlsub r{\isasymO}{\isasymE}{\isasymM}{\isacharunderscore}{\kern0pt}{\isasymN}{\isasymU}{\isasymM}{\isasymB}{\isasymE}{\isasymR}{\isacharunderscore}{\kern0pt}at{\isacharunderscore}{\kern0pt}pre{\isacharunderscore}{\kern0pt}def\isanewline}%
\SNIP{lemmas:dot-accessor-7}{%
\ \ dot\isactrlsub A\isactrlsub B\isactrlsub S\isactrlsub S\isactrlsub e\isactrlsub n\isactrlsub s\isactrlsub o\isactrlsub r{\isasymF}{\isasymI}{\isasymT}{\isasymT}{\isasymI}{\isasymN}{\isasymG}{\isasymP}{\isasymO}{\isasymS}{\isasymI}{\isasymT}{\isasymI}{\isasymO}{\isasymN}{\isacharunderscore}{\kern0pt}def\ dot\isactrlsub A\isactrlsub B\isactrlsub S\isactrlsub S\isactrlsub e\isactrlsub n\isactrlsub s\isactrlsub o\isactrlsub r{\isasymF}{\isasymI}{\isasymT}{\isasymT}{\isasymI}{\isasymN}{\isasymG}{\isasymP}{\isasymO}{\isasymS}{\isasymI}{\isasymT}{\isasymI}{\isasymO}{\isasymN}{\isacharunderscore}{\kern0pt}at{\isacharunderscore}{\kern0pt}pre{\isacharunderscore}{\kern0pt}def\isanewline}%
\SNIP{lemmas:dot-accessor-8}{%
\ \ dot\isactrlsub A\isactrlsub B\isactrlsub S\isactrlsub S\isactrlsub e\isactrlsub n\isactrlsub s\isactrlsub o\isactrlsub r{\isasymI}{\isasymD}{\isacharunderscore}{\kern0pt}def\ dot\isactrlsub A\isactrlsub B\isactrlsub S\isactrlsub S\isactrlsub e\isactrlsub n\isactrlsub s\isactrlsub o\isactrlsub r{\isasymI}{\isasymD}{\isacharunderscore}{\kern0pt}at{\isacharunderscore}{\kern0pt}pre{\isacharunderscore}{\kern0pt}def\isanewline}%
\SNIP{lemmas:dot-accessor-9}{%
\ \ dot\isactrlsub A\isactrlsub B\isactrlsub S\isactrlsub S\isactrlsub e\isactrlsub n\isactrlsub s\isactrlsub o\isactrlsub r{\isasymS}{\isasymE}{\isasymN}{\isasymS}{\isasymO}{\isasymR}{\isasymT}{\isasymY}{\isasymP}{\isasymE}{\isacharunderscore}{\kern0pt}def\ dot\isactrlsub A\isactrlsub B\isactrlsub S\isactrlsub S\isactrlsub e\isactrlsub n\isactrlsub s\isactrlsub o\isactrlsub r{\isasymS}{\isasymE}{\isasymN}{\isasymS}{\isasymO}{\isasymR}{\isasymT}{\isasymY}{\isasymP}{\isasymE}{\isacharunderscore}{\kern0pt}at{\isacharunderscore}{\kern0pt}pre{\isacharunderscore}{\kern0pt}def\isanewline}%
\SNIP{lemmas:dot-accessor-10}{%
\ \ dot\isactrlsub A\isactrlsub B\isactrlsub S\isactrlsub S\isactrlsub e\isactrlsub n\isactrlsub s\isactrlsub o\isactrlsub r{\isasymF}{\isasymI}{\isasymT}{\isasymT}{\isasymI}{\isasymN}{\isasymG}{\isasymD}{\isasymE}{\isasymP}{\isasymT}{\isasymH}{\isacharunderscore}{\kern0pt}def\ dot\isactrlsub A\isactrlsub B\isactrlsub S\isactrlsub S\isactrlsub e\isactrlsub n\isactrlsub s\isactrlsub o\isactrlsub r{\isasymF}{\isasymI}{\isasymT}{\isasymT}{\isasymI}{\isasymN}{\isasymG}{\isasymD}{\isasymE}{\isasymP}{\isasymT}{\isasymH}{\isacharunderscore}{\kern0pt}at{\isacharunderscore}{\kern0pt}pre{\isacharunderscore}{\kern0pt}def\isanewline}%
\SNIP{lemmas:dot-accessor-11}{%
\ \ dot\isactrlsub A\isactrlsub B\isactrlsub S\isactrlsub S\isactrlsub e\isactrlsub n\isactrlsub s\isactrlsub o\isactrlsub r{\isasymN}{\isasymU}{\isasymM}{\isasymB}{\isasymE}{\isasymR}{\isasymO}{\isasymF}{\isasymP}{\isasymI}{\isasymN}{\isasymS}{\isacharunderscore}{\kern0pt}def\ dot\isactrlsub A\isactrlsub B\isactrlsub S\isactrlsub S\isactrlsub e\isactrlsub n\isactrlsub s\isactrlsub o\isactrlsub r{\isasymN}{\isasymU}{\isasymM}{\isasymB}{\isasymE}{\isasymR}{\isasymO}{\isasymF}{\isasymP}{\isasymI}{\isasymN}{\isasymS}{\isacharunderscore}{\kern0pt}at{\isacharunderscore}{\kern0pt}pre{\isacharunderscore}{\kern0pt}def\isanewline}%
\SNIP{lemmas:dot-accessor-12}{%
\ \ dot\isactrlsub A\isactrlsub B\isactrlsub S\isactrlsub S\isactrlsub e\isactrlsub n\isactrlsub s\isactrlsub o\isactrlsub r{\isasymL}{\isasymE}{\isasymN}{\isasymG}{\isasymT}{\isasymH}{\isasymI}{\isasymN}{\isasymM}{\isasymM}{\isacharunderscore}{\kern0pt}def\ dot\isactrlsub A\isactrlsub B\isactrlsub S\isactrlsub S\isactrlsub e\isactrlsub n\isactrlsub s\isactrlsub o\isactrlsub r{\isasymL}{\isasymE}{\isasymN}{\isasymG}{\isasymT}{\isasymH}{\isasymI}{\isasymN}{\isasymM}{\isasymM}{\isacharunderscore}{\kern0pt}at{\isacharunderscore}{\kern0pt}pre{\isacharunderscore}{\kern0pt}def\isanewline}%
\SNIP{lemmas:dot-accessor-13}{%
\ \ dot\isactrlsub B\isactrlsub r\isactrlsub a\isactrlsub k\isactrlsub e\isactrlsub H\isactrlsub o\isactrlsub s\isactrlsub e{\isasymS}{\isasymP}{\isasymE}{\isasymC}{\isasymI}{\isasymF}{\isasymI}{\isasymC}{\isasymA}{\isasymT}{\isasymI}{\isasymO}{\isasymN}{\isasymT}{\isasymY}{\isasymP}{\isasymE}{\isacharunderscore}{\kern0pt}def\ dot\isactrlsub B\isactrlsub r\isactrlsub a\isactrlsub k\isactrlsub e\isactrlsub H\isactrlsub o\isactrlsub s\isactrlsub e{\isasymS}{\isasymP}{\isasymE}{\isasymC}{\isasymI}{\isasymF}{\isasymI}{\isasymC}{\isasymA}{\isasymT}{\isasymI}{\isasymO}{\isasymN}{\isasymT}{\isasymY}{\isasymP}{\isasymE}{\isacharunderscore}{\kern0pt}at{\isacharunderscore}{\kern0pt}pre{\isacharunderscore}{\kern0pt}def\isanewline}%
\SNIP{lemmas:dot-accessor-14}{%
\ \ dot\isactrlsub B\isactrlsub r\isactrlsub a\isactrlsub k\isactrlsub e\isactrlsub H\isactrlsub o\isactrlsub s\isactrlsub e{\isasymO}{\isasymE}{\isasymM}{\isacharunderscore}{\kern0pt}{\isasymN}{\isasymU}{\isasymM}{\isasymB}{\isasymE}{\isasymR}{\isacharunderscore}{\kern0pt}def\ dot\isactrlsub B\isactrlsub r\isactrlsub a\isactrlsub k\isactrlsub e\isactrlsub H\isactrlsub o\isactrlsub s\isactrlsub e{\isasymO}{\isasymE}{\isasymM}{\isacharunderscore}{\kern0pt}{\isasymN}{\isasymU}{\isasymM}{\isasymB}{\isasymE}{\isasymR}{\isacharunderscore}{\kern0pt}at{\isacharunderscore}{\kern0pt}pre{\isacharunderscore}{\kern0pt}def\isanewline}%
\SNIP{lemmas:dot-accessor-15}{%
\ \ dot\isactrlsub B\isactrlsub r\isactrlsub a\isactrlsub k\isactrlsub e\isactrlsub H\isactrlsub o\isactrlsub s\isactrlsub e{\isasymF}{\isasymI}{\isasymT}{\isasymT}{\isasymI}{\isasymN}{\isasymG}{\isasymP}{\isasymO}{\isasymS}{\isasymI}{\isasymT}{\isasymI}{\isasymO}{\isasymN}{\isacharunderscore}{\kern0pt}def\ dot\isactrlsub B\isactrlsub r\isactrlsub a\isactrlsub k\isactrlsub e\isactrlsub H\isactrlsub o\isactrlsub s\isactrlsub e{\isasymF}{\isasymI}{\isasymT}{\isasymT}{\isasymI}{\isasymN}{\isasymG}{\isasymP}{\isasymO}{\isasymS}{\isasymI}{\isasymT}{\isasymI}{\isasymO}{\isasymN}{\isacharunderscore}{\kern0pt}at{\isacharunderscore}{\kern0pt}pre{\isacharunderscore}{\kern0pt}def\isanewline}%
\SNIP{lemmas:dot-accessor-16}{%
\ \ dot\isactrlsub B\isactrlsub r\isactrlsub a\isactrlsub k\isactrlsub e\isactrlsub H\isactrlsub o\isactrlsub s\isactrlsub e{\isasymI}{\isasymD}{\isacharunderscore}{\kern0pt}def\ dot\isactrlsub B\isactrlsub r\isactrlsub a\isactrlsub k\isactrlsub e\isactrlsub H\isactrlsub o\isactrlsub s\isactrlsub e{\isasymI}{\isasymD}{\isacharunderscore}{\kern0pt}at{\isacharunderscore}{\kern0pt}pre{\isacharunderscore}{\kern0pt}def\isanewline}%
\SNIP{lemmas:dot-accessor-17}{%
\ \ dot\isactrlsub B\isactrlsub r\isactrlsub a\isactrlsub k\isactrlsub e\isactrlsub H\isactrlsub o\isactrlsub s\isactrlsub e{\isasymT}{\isasymH}{\isasymR}{\isasymE}{\isasymA}{\isasymD}{\isasymS}{\isasymI}{\isasymZ}{\isasymE}{\isadigit{1}}{\isacharunderscore}{\kern0pt}def\ dot\isactrlsub B\isactrlsub r\isactrlsub a\isactrlsub k\isactrlsub e\isactrlsub H\isactrlsub o\isactrlsub s\isactrlsub e{\isasymT}{\isasymH}{\isasymR}{\isasymE}{\isasymA}{\isasymD}{\isasymS}{\isasymI}{\isasymZ}{\isasymE}{\isadigit{1}}{\isacharunderscore}{\kern0pt}at{\isacharunderscore}{\kern0pt}pre{\isacharunderscore}{\kern0pt}def\isanewline}%
\SNIP{lemmas:dot-accessor-18}{%
\ \ dot\isactrlsub B\isactrlsub r\isactrlsub a\isactrlsub k\isactrlsub e\isactrlsub H\isactrlsub o\isactrlsub s\isactrlsub e{\isasymT}{\isasymH}{\isasymR}{\isasymE}{\isasymA}{\isasymD}{\isasymS}{\isasymI}{\isasymZ}{\isasymE}{\isadigit{2}}{\isacharunderscore}{\kern0pt}def\ dot\isactrlsub B\isactrlsub r\isactrlsub a\isactrlsub k\isactrlsub e\isactrlsub H\isactrlsub o\isactrlsub s\isactrlsub e{\isasymT}{\isasymH}{\isasymR}{\isasymE}{\isasymA}{\isasymD}{\isasymS}{\isasymI}{\isasymZ}{\isasymE}{\isadigit{2}}{\isacharunderscore}{\kern0pt}at{\isacharunderscore}{\kern0pt}pre{\isacharunderscore}{\kern0pt}def\isanewline}%
\SNIP{lemmas:dot-accessor-19}{%
\ \ dot\isactrlsub B\isactrlsub r\isactrlsub a\isactrlsub k\isactrlsub e\isactrlsub H\isactrlsub o\isactrlsub s\isactrlsub e{\isasymL}{\isasymE}{\isasymN}{\isasymG}{\isasymT}{\isasymH}{\isasymI}{\isasymN}{\isasymM}{\isasymM}{\isacharunderscore}{\kern0pt}def\ dot\isactrlsub B\isactrlsub r\isactrlsub a\isactrlsub k\isactrlsub e\isactrlsub H\isactrlsub o\isactrlsub s\isactrlsub e{\isasymL}{\isasymE}{\isasymN}{\isasymG}{\isasymT}{\isasymH}{\isasymI}{\isasymN}{\isasymM}{\isasymM}{\isacharunderscore}{\kern0pt}at{\isacharunderscore}{\kern0pt}pre{\isacharunderscore}{\kern0pt}def\isanewline}%
\SNIP{lemmas:dot-accessor-20}{%
\ \ dot\isactrlsub B\isactrlsub r\isactrlsub a\isactrlsub k\isactrlsub e\isactrlsub D\isactrlsub i\isactrlsub s\isactrlsub k{\isasymS}{\isasymP}{\isasymE}{\isasymC}{\isasymI}{\isasymF}{\isasymI}{\isasymC}{\isasymA}{\isasymT}{\isasymI}{\isasymO}{\isasymN}{\isasymT}{\isasymY}{\isasymP}{\isasymE}{\isacharunderscore}{\kern0pt}def\ dot\isactrlsub B\isactrlsub r\isactrlsub a\isactrlsub k\isactrlsub e\isactrlsub D\isactrlsub i\isactrlsub s\isactrlsub k{\isasymS}{\isasymP}{\isasymE}{\isasymC}{\isasymI}{\isasymF}{\isasymI}{\isasymC}{\isasymA}{\isasymT}{\isasymI}{\isasymO}{\isasymN}{\isasymT}{\isasymY}{\isasymP}{\isasymE}{\isacharunderscore}{\kern0pt}at{\isacharunderscore}{\kern0pt}pre{\isacharunderscore}{\kern0pt}def\isanewline}%
\SNIP{lemmas:dot-accessor-21}{%
\ \ dot\isactrlsub B\isactrlsub r\isactrlsub a\isactrlsub k\isactrlsub e\isactrlsub D\isactrlsub i\isactrlsub s\isactrlsub k{\isasymO}{\isasymE}{\isasymM}{\isacharunderscore}{\kern0pt}{\isasymN}{\isasymU}{\isasymM}{\isasymB}{\isasymE}{\isasymR}{\isacharunderscore}{\kern0pt}def\ dot\isactrlsub B\isactrlsub r\isactrlsub a\isactrlsub k\isactrlsub e\isactrlsub D\isactrlsub i\isactrlsub s\isactrlsub k{\isasymO}{\isasymE}{\isasymM}{\isacharunderscore}{\kern0pt}{\isasymN}{\isasymU}{\isasymM}{\isasymB}{\isasymE}{\isasymR}{\isacharunderscore}{\kern0pt}at{\isacharunderscore}{\kern0pt}pre{\isacharunderscore}{\kern0pt}def\isanewline}%
\SNIP{lemmas:dot-accessor-22}{%
\ \ dot\isactrlsub B\isactrlsub r\isactrlsub a\isactrlsub k\isactrlsub e\isactrlsub D\isactrlsub i\isactrlsub s\isactrlsub k{\isasymF}{\isasymI}{\isasymT}{\isasymT}{\isasymI}{\isasymN}{\isasymG}{\isasymP}{\isasymO}{\isasymS}{\isasymI}{\isasymT}{\isasymI}{\isasymO}{\isasymN}{\isacharunderscore}{\kern0pt}def\ dot\isactrlsub B\isactrlsub r\isactrlsub a\isactrlsub k\isactrlsub e\isactrlsub D\isactrlsub i\isactrlsub s\isactrlsub k{\isasymF}{\isasymI}{\isasymT}{\isasymT}{\isasymI}{\isasymN}{\isasymG}{\isasymP}{\isasymO}{\isasymS}{\isasymI}{\isasymT}{\isasymI}{\isasymO}{\isasymN}{\isacharunderscore}{\kern0pt}at{\isacharunderscore}{\kern0pt}pre{\isacharunderscore}{\kern0pt}def\isanewline}%
\SNIP{lemmas:dot-accessor-23}{%
\ \ dot\isactrlsub B\isactrlsub r\isactrlsub a\isactrlsub k\isactrlsub e\isactrlsub D\isactrlsub i\isactrlsub s\isactrlsub k{\isasymI}{\isasymD}{\isacharunderscore}{\kern0pt}def\ dot\isactrlsub B\isactrlsub r\isactrlsub a\isactrlsub k\isactrlsub e\isactrlsub D\isactrlsub i\isactrlsub s\isactrlsub k{\isasymI}{\isasymD}{\isacharunderscore}{\kern0pt}at{\isacharunderscore}{\kern0pt}pre{\isacharunderscore}{\kern0pt}def\isanewline}%
\SNIP{lemmas:dot-accessor-24}{%
\ \ dot\isactrlsub B\isactrlsub r\isactrlsub a\isactrlsub k\isactrlsub e\isactrlsub D\isactrlsub i\isactrlsub s\isactrlsub k{\isasymD}{\isasymI}{\isasymA}{\isasymM}{\isasymE}{\isasymT}{\isasymE}{\isasymR}{\isasymI}{\isasymN}{\isasymM}{\isasymM}{\isacharunderscore}{\kern0pt}def\ dot\isactrlsub B\isactrlsub r\isactrlsub a\isactrlsub k\isactrlsub e\isactrlsub D\isactrlsub i\isactrlsub s\isactrlsub k{\isasymD}{\isasymI}{\isasymA}{\isasymM}{\isasymE}{\isasymT}{\isasymE}{\isasymR}{\isasymI}{\isasymN}{\isasymM}{\isasymM}{\isacharunderscore}{\kern0pt}at{\isacharunderscore}{\kern0pt}pre{\isacharunderscore}{\kern0pt}def\isanewline}%
\SNIP{lemmas:dot-accessor-25}{%
\ \ dot\isactrlsub B\isactrlsub r\isactrlsub a\isactrlsub k\isactrlsub e\isactrlsub D\isactrlsub i\isactrlsub s\isactrlsub k{\isasymC}{\isasymE}{\isasymN}{\isasymT}{\isasymE}{\isasymR}{\isasymI}{\isasymN}{\isasymG}{\isasymD}{\isasymI}{\isasymA}{\isasymM}{\isasymE}{\isasymT}{\isasymE}{\isasymR}{\isasymI}{\isasymN}{\isasymM}{\isasymM}{\isacharunderscore}{\kern0pt}def\isanewline}%
\SNIP{lemmas:dot-accessor-26}{%
\ \ dot\isactrlsub B\isactrlsub r\isactrlsub a\isactrlsub k\isactrlsub e\isactrlsub D\isactrlsub i\isactrlsub s\isactrlsub k{\isasymC}{\isasymE}{\isasymN}{\isasymT}{\isasymE}{\isasymR}{\isasymI}{\isasymN}{\isasymG}{\isasymD}{\isasymI}{\isasymA}{\isasymM}{\isasymE}{\isasymT}{\isasymE}{\isasymR}{\isasymI}{\isasymN}{\isasymM}{\isasymM}{\isacharunderscore}{\kern0pt}at{\isacharunderscore}{\kern0pt}pre{\isacharunderscore}{\kern0pt}def\isanewline}%
\SNIP{lemmas:dot-accessor-27}{%
\ \ dot\isactrlsub B\isactrlsub r\isactrlsub a\isactrlsub k\isactrlsub e\isactrlsub D\isactrlsub i\isactrlsub s\isactrlsub k{\isasymR}{\isasymI}{\isasymM}{\isasymH}{\isasymO}{\isasymL}{\isasymE}{\isasymN}{\isasymU}{\isasymM}{\isasymB}{\isasymE}{\isasymR}{\isacharunderscore}{\kern0pt}def\ dot\isactrlsub B\isactrlsub r\isactrlsub a\isactrlsub k\isactrlsub e\isactrlsub D\isactrlsub i\isactrlsub s\isactrlsub k{\isasymR}{\isasymI}{\isasymM}{\isasymH}{\isasymO}{\isasymL}{\isasymE}{\isasymN}{\isasymU}{\isasymM}{\isasymB}{\isasymE}{\isasymR}{\isacharunderscore}{\kern0pt}at{\isacharunderscore}{\kern0pt}pre{\isacharunderscore}{\kern0pt}def\isanewline}%
\SNIP{lemmas:dot-accessor-28}{%
\ \ dot\isactrlsub B\isactrlsub r\isactrlsub a\isactrlsub k\isactrlsub e\isactrlsub D\isactrlsub i\isactrlsub s\isactrlsub k{\isasymH}{\isasymO}{\isasymL}{\isasymE}{\isasymA}{\isasymR}{\isasymR}{\isasymA}{\isasymN}{\isasymG}{\isasymE}{\isasymM}{\isasymE}{\isasymN}{\isasymT}{\isasymN}{\isasymU}{\isasymM}{\isasymB}{\isasymE}{\isasymR}{\isacharunderscore}{\kern0pt}def\isanewline}%
\SNIP{lemmas:dot-accessor-29}{%
\ \ dot\isactrlsub B\isactrlsub r\isactrlsub a\isactrlsub k\isactrlsub e\isactrlsub D\isactrlsub i\isactrlsub s\isactrlsub k{\isasymH}{\isasymO}{\isasymL}{\isasymE}{\isasymA}{\isasymR}{\isasymR}{\isasymA}{\isasymN}{\isasymG}{\isasymE}{\isasymM}{\isasymE}{\isasymN}{\isasymT}{\isasymN}{\isasymU}{\isasymM}{\isasymB}{\isasymE}{\isasymR}{\isacharunderscore}{\kern0pt}at{\isacharunderscore}{\kern0pt}pre{\isacharunderscore}{\kern0pt}def\isanewline}%
\SNIP{lemmas:dot-accessor-30}{%
\ \ dot\isactrlsub B\isactrlsub r\isactrlsub a\isactrlsub k\isactrlsub e\isactrlsub D\isactrlsub i\isactrlsub s\isactrlsub k{\isasymB}{\isasymO}{\isasymL}{\isasymT}{\isasymH}{\isasymO}{\isasymL}{\isasymE}{\isasymC}{\isasymI}{\isasymR}{\isasymC}{\isasymL}{\isasymE}{\isasymI}{\isasymN}{\isasymM}{\isasymM}{\isacharunderscore}{\kern0pt}def\ dot\isactrlsub B\isactrlsub r\isactrlsub a\isactrlsub k\isactrlsub e\isactrlsub D\isactrlsub i\isactrlsub s\isactrlsub k{\isasymB}{\isasymO}{\isasymL}{\isasymT}{\isasymH}{\isasymO}{\isasymL}{\isasymE}{\isasymC}{\isasymI}{\isasymR}{\isasymC}{\isasymL}{\isasymE}{\isasymI}{\isasymN}{\isasymM}{\isasymM}{\isacharunderscore}{\kern0pt}at{\isacharunderscore}{\kern0pt}pre{\isacharunderscore}{\kern0pt}def\isanewline}%
\SNIP{lemmas:dot-accessor-31}{%
\ \ dot\isactrlsub B\isactrlsub r\isactrlsub a\isactrlsub k\isactrlsub e\isactrlsub D\isactrlsub i\isactrlsub s\isactrlsub k{\isasymB}{\isasymR}{\isasymA}{\isasymK}{\isasymE}{\isasymD}{\isasymI}{\isasymS}{\isasymK}{\isasymT}{\isasymH}{\isasymI}{\isasymC}{\isasymK}{\isasymN}{\isasymE}{\isasymS}{\isasymS}{\isasymI}{\isasymN}{\isasymM}{\isasymM}{\isacharunderscore}{\kern0pt}def\isanewline}%
\SNIP{lemmas:dot-accessor-32}{%
\ \ dot\isactrlsub B\isactrlsub r\isactrlsub a\isactrlsub k\isactrlsub e\isactrlsub D\isactrlsub i\isactrlsub s\isactrlsub k{\isasymB}{\isasymR}{\isasymA}{\isasymK}{\isasymE}{\isasymD}{\isasymI}{\isasymS}{\isasymK}{\isasymT}{\isasymH}{\isasymI}{\isasymC}{\isasymK}{\isasymN}{\isasymE}{\isasymS}{\isasymS}{\isasymI}{\isasymN}{\isasymM}{\isasymM}{\isacharunderscore}{\kern0pt}at{\isacharunderscore}{\kern0pt}pre{\isacharunderscore}{\kern0pt}def\isanewline}%
\SNIP{lemmas:dot-accessor-33}{%
\ \ dot\isactrlsub B\isactrlsub r\isactrlsub a\isactrlsub k\isactrlsub e\isactrlsub D\isactrlsub i\isactrlsub s\isactrlsub k{\isasymM}{\isasymI}{\isasymN}{\isasymI}{\isasymM}{\isasymU}{\isasymM}{\isasymT}{\isasymH}{\isasymI}{\isasymC}{\isasymK}{\isasymN}{\isasymE}{\isasymS}{\isasymS}{\isasymI}{\isasymN}{\isasymM}{\isasymM}{\isacharunderscore}{\kern0pt}def\isanewline}%
\SNIP{lemmas:dot-accessor-34}{%
\ \ dot\isactrlsub B\isactrlsub r\isactrlsub a\isactrlsub k\isactrlsub e\isactrlsub D\isactrlsub i\isactrlsub s\isactrlsub k{\isasymM}{\isasymI}{\isasymN}{\isasymI}{\isasymM}{\isasymU}{\isasymM}{\isasymT}{\isasymH}{\isasymI}{\isasymC}{\isasymK}{\isasymN}{\isasymE}{\isasymS}{\isasymS}{\isasymI}{\isasymN}{\isasymM}{\isasymM}{\isacharunderscore}{\kern0pt}at{\isacharunderscore}{\kern0pt}pre{\isacharunderscore}{\kern0pt}def\isanewline}%
\SNIP{lemmas:dot-accessor-35}{%
\ \ dot\isactrlsub B\isactrlsub r\isactrlsub a\isactrlsub k\isactrlsub e\isactrlsub D\isactrlsub i\isactrlsub s\isactrlsub k{\isasymV}{\isasymE}{\isasymN}{\isasymT}{\isasymI}{\isasymL}{\isasymA}{\isasymT}{\isasymE}{\isasymD}{\isacharunderscore}{\kern0pt}def\ dot\isactrlsub B\isactrlsub r\isactrlsub a\isactrlsub k\isactrlsub e\isactrlsub D\isactrlsub i\isactrlsub s\isactrlsub k{\isasymV}{\isasymE}{\isasymN}{\isasymT}{\isasymI}{\isasymL}{\isasymA}{\isasymT}{\isasymE}{\isasymD}{\isacharunderscore}{\kern0pt}at{\isacharunderscore}{\kern0pt}pre{\isacharunderscore}{\kern0pt}def\isanewline}%
\SNIP{lemmas:dot-accessor-36}{%
\ \ dot\isactrlsub B\isactrlsub r\isactrlsub a\isactrlsub k\isactrlsub e\isactrlsub P\isactrlsub a\isactrlsub d{\isasymS}{\isasymP}{\isasymE}{\isasymC}{\isasymI}{\isasymF}{\isasymI}{\isasymC}{\isasymA}{\isasymT}{\isasymI}{\isasymO}{\isasymN}{\isasymT}{\isasymY}{\isasymP}{\isasymE}{\isacharunderscore}{\kern0pt}def\ dot\isactrlsub B\isactrlsub r\isactrlsub a\isactrlsub k\isactrlsub e\isactrlsub P\isactrlsub a\isactrlsub d{\isasymS}{\isasymP}{\isasymE}{\isasymC}{\isasymI}{\isasymF}{\isasymI}{\isasymC}{\isasymA}{\isasymT}{\isasymI}{\isasymO}{\isasymN}{\isasymT}{\isasymY}{\isasymP}{\isasymE}{\isacharunderscore}{\kern0pt}at{\isacharunderscore}{\kern0pt}pre{\isacharunderscore}{\kern0pt}def\isanewline}%
\SNIP{lemmas:dot-accessor-37}{%
\ \ dot\isactrlsub B\isactrlsub r\isactrlsub a\isactrlsub k\isactrlsub e\isactrlsub P\isactrlsub a\isactrlsub d{\isasymO}{\isasymE}{\isasymM}{\isacharunderscore}{\kern0pt}{\isasymN}{\isasymU}{\isasymM}{\isasymB}{\isasymE}{\isasymR}{\isacharunderscore}{\kern0pt}def\ dot\isactrlsub B\isactrlsub r\isactrlsub a\isactrlsub k\isactrlsub e\isactrlsub P\isactrlsub a\isactrlsub d{\isasymO}{\isasymE}{\isasymM}{\isacharunderscore}{\kern0pt}{\isasymN}{\isasymU}{\isasymM}{\isasymB}{\isasymE}{\isasymR}{\isacharunderscore}{\kern0pt}at{\isacharunderscore}{\kern0pt}pre{\isacharunderscore}{\kern0pt}def\isanewline}%
\SNIP{lemmas:dot-accessor-38}{%
\ \ dot\isactrlsub B\isactrlsub r\isactrlsub a\isactrlsub k\isactrlsub e\isactrlsub P\isactrlsub a\isactrlsub d{\isasymF}{\isasymI}{\isasymT}{\isasymT}{\isasymI}{\isasymN}{\isasymG}{\isasymP}{\isasymO}{\isasymS}{\isasymI}{\isasymT}{\isasymI}{\isasymO}{\isasymN}{\isacharunderscore}{\kern0pt}def\ dot\isactrlsub B\isactrlsub r\isactrlsub a\isactrlsub k\isactrlsub e\isactrlsub P\isactrlsub a\isactrlsub d{\isasymF}{\isasymI}{\isasymT}{\isasymT}{\isasymI}{\isasymN}{\isasymG}{\isasymP}{\isasymO}{\isasymS}{\isasymI}{\isasymT}{\isasymI}{\isasymO}{\isasymN}{\isacharunderscore}{\kern0pt}at{\isacharunderscore}{\kern0pt}pre{\isacharunderscore}{\kern0pt}def\isanewline}%
\SNIP{lemmas:dot-accessor-39}{%
\ \ dot\isactrlsub B\isactrlsub r\isactrlsub a\isactrlsub k\isactrlsub e\isactrlsub P\isactrlsub a\isactrlsub d{\isasymI}{\isasymD}{\isacharunderscore}{\kern0pt}def\ dot\isactrlsub B\isactrlsub r\isactrlsub a\isactrlsub k\isactrlsub e\isactrlsub P\isactrlsub a\isactrlsub d{\isasymI}{\isasymD}{\isacharunderscore}{\kern0pt}at{\isacharunderscore}{\kern0pt}pre{\isacharunderscore}{\kern0pt}def\isanewline}%
\SNIP{lemmas:dot-accessor-40}{%
\ \ dot\isactrlsub B\isactrlsub r\isactrlsub a\isactrlsub k\isactrlsub e\isactrlsub P\isactrlsub a\isactrlsub d{\isasymW}{\isasymE}{\isasymA}{\isasymR}{\isasymW}{\isasymA}{\isasymR}{\isasymN}{\isasymI}{\isasymN}{\isasymG}{\isacharunderscore}{\kern0pt}def\ dot\isactrlsub B\isactrlsub r\isactrlsub a\isactrlsub k\isactrlsub e\isactrlsub P\isactrlsub a\isactrlsub d{\isasymW}{\isasymE}{\isasymA}{\isasymR}{\isasymW}{\isasymA}{\isasymR}{\isasymN}{\isasymI}{\isasymN}{\isasymG}{\isacharunderscore}{\kern0pt}at{\isacharunderscore}{\kern0pt}pre{\isacharunderscore}{\kern0pt}def\isanewline}%
\SNIP{lemmas:dot-accessor-41}{%
\ \ dot\isactrlsub B\isactrlsub r\isactrlsub a\isactrlsub k\isactrlsub e\isactrlsub P\isactrlsub a\isactrlsub d{\isasymH}{\isasymE}{\isasymI}{\isasymG}{\isasymH}{\isasymT}{\isasymI}{\isasymN}{\isasymM}{\isasymM}{\isacharunderscore}{\kern0pt}def\ dot\isactrlsub B\isactrlsub r\isactrlsub a\isactrlsub k\isactrlsub e\isactrlsub P\isactrlsub a\isactrlsub d{\isasymH}{\isasymE}{\isasymI}{\isasymG}{\isasymH}{\isasymT}{\isasymI}{\isasymN}{\isasymM}{\isasymM}{\isacharunderscore}{\kern0pt}at{\isacharunderscore}{\kern0pt}pre{\isacharunderscore}{\kern0pt}def\isanewline}%
\SNIP{lemmas:dot-accessor-42}{%
\ \ dot\isactrlsub B\isactrlsub r\isactrlsub a\isactrlsub k\isactrlsub e\isactrlsub P\isactrlsub a\isactrlsub d{\isasymW}{\isasymI}{\isasymD}{\isasymT}{\isasymH}{\isasymT}{\isasymI}{\isasymN}{\isasymM}{\isasymM}{\isacharunderscore}{\kern0pt}def\ dot\isactrlsub B\isactrlsub r\isactrlsub a\isactrlsub k\isactrlsub e\isactrlsub P\isactrlsub a\isactrlsub d{\isasymW}{\isasymI}{\isasymD}{\isasymT}{\isasymH}{\isasymT}{\isasymI}{\isasymN}{\isasymM}{\isasymM}{\isacharunderscore}{\kern0pt}at{\isacharunderscore}{\kern0pt}pre{\isacharunderscore}{\kern0pt}def\isanewline}%
\SNIP{lemmas:dot-accessor-43}{%
\ \ dot\isactrlsub B\isactrlsub r\isactrlsub a\isactrlsub k\isactrlsub e\isactrlsub P\isactrlsub a\isactrlsub d{\isasymT}{\isasymH}{\isasymI}{\isasymC}{\isasymK}{\isasymN}{\isasymE}{\isasymS}{\isasymS}{\isasymI}{\isasymN}{\isasymM}{\isasymM}{\isacharunderscore}{\kern0pt}def\ dot\isactrlsub B\isactrlsub r\isactrlsub a\isactrlsub k\isactrlsub e\isactrlsub P\isactrlsub a\isactrlsub d{\isasymT}{\isasymH}{\isasymI}{\isasymC}{\isasymK}{\isasymN}{\isasymE}{\isasymS}{\isasymS}{\isasymI}{\isasymN}{\isasymM}{\isasymM}{\isacharunderscore}{\kern0pt}at{\isacharunderscore}{\kern0pt}pre{\isacharunderscore}{\kern0pt}def\isanewline}%
\SNIP{lemmas:dot-accessor-44}{%
\ \ dot\isactrlsub B\isactrlsub r\isactrlsub a\isactrlsub k\isactrlsub e\isactrlsub C\isactrlsub a\isactrlsub l\isactrlsub i\isactrlsub p\isactrlsub e\isactrlsub r{\isasymS}{\isasymP}{\isasymE}{\isasymC}{\isasymI}{\isasymF}{\isasymI}{\isasymC}{\isasymA}{\isasymT}{\isasymI}{\isasymO}{\isasymN}{\isasymT}{\isasymY}{\isasymP}{\isasymE}{\isacharunderscore}{\kern0pt}def\ dot\isactrlsub B\isactrlsub r\isactrlsub a\isactrlsub k\isactrlsub e\isactrlsub C\isactrlsub a\isactrlsub l\isactrlsub i\isactrlsub p\isactrlsub e\isactrlsub r{\isasymS}{\isasymP}{\isasymE}{\isasymC}{\isasymI}{\isasymF}{\isasymI}{\isasymC}{\isasymA}{\isasymT}{\isasymI}{\isasymO}{\isasymN}{\isasymT}{\isasymY}{\isasymP}{\isasymE}{\isacharunderscore}{\kern0pt}at{\isacharunderscore}{\kern0pt}pre{\isacharunderscore}{\kern0pt}def\isanewline}%
\SNIP{lemmas:dot-accessor-45}{%
\ \ dot\isactrlsub B\isactrlsub r\isactrlsub a\isactrlsub k\isactrlsub e\isactrlsub C\isactrlsub a\isactrlsub l\isactrlsub i\isactrlsub p\isactrlsub e\isactrlsub r{\isasymO}{\isasymE}{\isasymM}{\isacharunderscore}{\kern0pt}{\isasymN}{\isasymU}{\isasymM}{\isasymB}{\isasymE}{\isasymR}{\isacharunderscore}{\kern0pt}def\ dot\isactrlsub B\isactrlsub r\isactrlsub a\isactrlsub k\isactrlsub e\isactrlsub C\isactrlsub a\isactrlsub l\isactrlsub i\isactrlsub p\isactrlsub e\isactrlsub r{\isasymO}{\isasymE}{\isasymM}{\isacharunderscore}{\kern0pt}{\isasymN}{\isasymU}{\isasymM}{\isasymB}{\isasymE}{\isasymR}{\isacharunderscore}{\kern0pt}at{\isacharunderscore}{\kern0pt}pre{\isacharunderscore}{\kern0pt}def\isanewline}%
\SNIP{lemmas:dot-accessor-46}{%
\ \ dot\isactrlsub B\isactrlsub r\isactrlsub a\isactrlsub k\isactrlsub e\isactrlsub C\isactrlsub a\isactrlsub l\isactrlsub i\isactrlsub p\isactrlsub e\isactrlsub r{\isasymF}{\isasymI}{\isasymT}{\isasymT}{\isasymI}{\isasymN}{\isasymG}{\isasymP}{\isasymO}{\isasymS}{\isasymI}{\isasymT}{\isasymI}{\isasymO}{\isasymN}{\isacharunderscore}{\kern0pt}def\ dot\isactrlsub B\isactrlsub r\isactrlsub a\isactrlsub k\isactrlsub e\isactrlsub C\isactrlsub a\isactrlsub l\isactrlsub i\isactrlsub p\isactrlsub e\isactrlsub r{\isasymF}{\isasymI}{\isasymT}{\isasymT}{\isasymI}{\isasymN}{\isasymG}{\isasymP}{\isasymO}{\isasymS}{\isasymI}{\isasymT}{\isasymI}{\isasymO}{\isasymN}{\isacharunderscore}{\kern0pt}at{\isacharunderscore}{\kern0pt}pre{\isacharunderscore}{\kern0pt}def\isanewline}%
\SNIP{lemmas:dot-accessor-47}{%
\ \ dot\isactrlsub B\isactrlsub r\isactrlsub a\isactrlsub k\isactrlsub e\isactrlsub C\isactrlsub a\isactrlsub l\isactrlsub i\isactrlsub p\isactrlsub e\isactrlsub r{\isasymI}{\isasymD}{\isacharunderscore}{\kern0pt}def\ dot\isactrlsub B\isactrlsub r\isactrlsub a\isactrlsub k\isactrlsub e\isactrlsub C\isactrlsub a\isactrlsub l\isactrlsub i\isactrlsub p\isactrlsub e\isactrlsub r{\isasymI}{\isasymD}{\isacharunderscore}{\kern0pt}at{\isacharunderscore}{\kern0pt}pre{\isacharunderscore}{\kern0pt}def\isanewline}%
\SNIP{lemmas:dot-accessor-48}{%
\ \ dot\isactrlsub B\isactrlsub r\isactrlsub a\isactrlsub k\isactrlsub e\isactrlsub C\isactrlsub a\isactrlsub l\isactrlsub i\isactrlsub p\isactrlsub e\isactrlsub r{\isasymB}{\isasymR}{\isasymA}{\isasymK}{\isasymE}{\isasymP}{\isasymA}{\isasymD}{\isasymS}{\isacharunderscore}{\kern0pt}def\ dot\isactrlsub B\isactrlsub r\isactrlsub a\isactrlsub k\isactrlsub e\isactrlsub C\isactrlsub a\isactrlsub l\isactrlsub i\isactrlsub p\isactrlsub e\isactrlsub r{\isasymB}{\isasymR}{\isasymA}{\isasymK}{\isasymE}{\isasymP}{\isasymA}{\isasymD}{\isasymS}{\isacharunderscore}{\kern0pt}at{\isacharunderscore}{\kern0pt}pre{\isacharunderscore}{\kern0pt}def\isanewline}%
\SNIP{lemmas:dot-accessor-49}{%
\ \ dot\isactrlsub B\isactrlsub r\isactrlsub a\isactrlsub k\isactrlsub e\isactrlsub C\isactrlsub a\isactrlsub l\isactrlsub i\isactrlsub p\isactrlsub e\isactrlsub r{\isasymP}{\isasymI}{\isasymS}{\isasymT}{\isasymO}{\isasymN}{\isasymD}{\isasymI}{\isasymA}{\isasymM}{\isasymE}{\isasymT}{\isasymE}{\isasymR}{\isasymI}{\isasymN}{\isasymM}{\isasymM}{\isacharunderscore}{\kern0pt}def\isanewline}%
\SNIP{lemmas:dot-accessor-50}{%
\ \ dot\isactrlsub B\isactrlsub r\isactrlsub a\isactrlsub k\isactrlsub e\isactrlsub C\isactrlsub a\isactrlsub l\isactrlsub i\isactrlsub p\isactrlsub e\isactrlsub r{\isasymP}{\isasymI}{\isasymS}{\isasymT}{\isasymO}{\isasymN}{\isasymD}{\isasymI}{\isasymA}{\isasymM}{\isasymE}{\isasymT}{\isasymE}{\isasymR}{\isasymI}{\isasymN}{\isasymM}{\isasymM}{\isacharunderscore}{\kern0pt}at{\isacharunderscore}{\kern0pt}pre{\isacharunderscore}{\kern0pt}def\isanewline}%
\SNIP{lemmas:dot-accessor-51}{%
\ \ dot\isactrlsub B\isactrlsub r\isactrlsub a\isactrlsub k\isactrlsub e\isactrlsub C\isactrlsub a\isactrlsub l\isactrlsub i\isactrlsub p\isactrlsub e\isactrlsub r{\isasymB}{\isasymR}{\isasymA}{\isasymK}{\isasymE}{\isasymD}{\isasymI}{\isasymS}{\isasymK}{\isasymT}{\isasymH}{\isasymI}{\isasymC}{\isasymK}{\isasymN}{\isasymE}{\isasymS}{\isasymS}{\isasymI}{\isasymN}{\isasymM}{\isasymM}{\isacharunderscore}{\kern0pt}def\isanewline}%
\SNIP{lemmas:dot-accessor-52}{%
\ \ dot\isactrlsub B\isactrlsub r\isactrlsub a\isactrlsub k\isactrlsub e\isactrlsub C\isactrlsub a\isactrlsub l\isactrlsub i\isactrlsub p\isactrlsub e\isactrlsub r{\isasymB}{\isasymR}{\isasymA}{\isasymK}{\isasymE}{\isasymD}{\isasymI}{\isasymS}{\isasymK}{\isasymT}{\isasymH}{\isasymI}{\isasymC}{\isasymK}{\isasymN}{\isasymE}{\isasymS}{\isasymS}{\isasymI}{\isasymN}{\isasymM}{\isasymM}{\isacharunderscore}{\kern0pt}at{\isacharunderscore}{\kern0pt}pre{\isacharunderscore}{\kern0pt}def\isanewline}%
\SNIP{lemmas:dot-accessor-53}{%
\ \ dot\isactrlsub P\isactrlsub a\isactrlsub r\isactrlsub a\isactrlsub m\isactrlsub e\isactrlsub t\isactrlsub e\isactrlsub r{\isasymI}{\isasymD}{\isacharunderscore}{\kern0pt}def\ dot\isactrlsub P\isactrlsub a\isactrlsub r\isactrlsub a\isactrlsub m\isactrlsub e\isactrlsub t\isactrlsub e\isactrlsub r{\isasymI}{\isasymD}{\isacharunderscore}{\kern0pt}at{\isacharunderscore}{\kern0pt}pre{\isacharunderscore}{\kern0pt}def\isanewline}%
\SNIP{lemmas:dot-accessor-54}{%
\ \ dot\isactrlsub P\isactrlsub a\isactrlsub r\isactrlsub a\isactrlsub m\isactrlsub e\isactrlsub t\isactrlsub e\isactrlsub r{\isasymN}{\isasymA}{\isasymM}{\isasymE}{\isacharunderscore}{\kern0pt}def\ dot\isactrlsub P\isactrlsub a\isactrlsub r\isactrlsub a\isactrlsub m\isactrlsub e\isactrlsub t\isactrlsub e\isactrlsub r{\isasymN}{\isasymA}{\isasymM}{\isasymE}{\isacharunderscore}{\kern0pt}at{\isacharunderscore}{\kern0pt}pre{\isacharunderscore}{\kern0pt}def\isanewline}%
\SNIP{lemmas:dot-accessor-55}{%
\ \ dot\isactrlsub P\isactrlsub a\isactrlsub r\isactrlsub a\isactrlsub m\isactrlsub e\isactrlsub t\isactrlsub e\isactrlsub r{\isasymD}{\isasymE}{\isasymS}{\isasymC}{\isasymR}{\isasymI}{\isasymP}{\isasymT}{\isasymI}{\isasymO}{\isasymN}{\isacharunderscore}{\kern0pt}def\ dot\isactrlsub P\isactrlsub a\isactrlsub r\isactrlsub a\isactrlsub m\isactrlsub e\isactrlsub t\isactrlsub e\isactrlsub r{\isasymD}{\isasymE}{\isasymS}{\isasymC}{\isasymR}{\isasymI}{\isasymP}{\isasymT}{\isasymI}{\isasymO}{\isasymN}{\isacharunderscore}{\kern0pt}at{\isacharunderscore}{\kern0pt}pre{\isacharunderscore}{\kern0pt}def\isanewline}%
\SNIP{lemmas:dot-accessor-56}{%
\ \ dot\isactrlsub N\isactrlsub a\isactrlsub m\isactrlsub e\isactrlsub s\isactrlsub p\isactrlsub a\isactrlsub c\isactrlsub e{\isasymI}{\isasymD}{\isacharunderscore}{\kern0pt}def\ dot\isactrlsub N\isactrlsub a\isactrlsub m\isactrlsub e\isactrlsub s\isactrlsub p\isactrlsub a\isactrlsub c\isactrlsub e{\isasymI}{\isasymD}{\isacharunderscore}{\kern0pt}at{\isacharunderscore}{\kern0pt}pre{\isacharunderscore}{\kern0pt}def\isanewline}%
\SNIP{lemmas:dot-accessor-57}{%
\ \ dot\isactrlsub N\isactrlsub a\isactrlsub m\isactrlsub e\isactrlsub s\isactrlsub p\isactrlsub a\isactrlsub c\isactrlsub e{\isasymN}{\isasymA}{\isasymM}{\isasymE}{\isacharunderscore}{\kern0pt}def\ dot\isactrlsub N\isactrlsub a\isactrlsub m\isactrlsub e\isactrlsub s\isactrlsub p\isactrlsub a\isactrlsub c\isactrlsub e{\isasymN}{\isasymA}{\isasymM}{\isasymE}{\isacharunderscore}{\kern0pt}at{\isacharunderscore}{\kern0pt}pre{\isacharunderscore}{\kern0pt}def\isanewline}%
\SNIP{lemmas:dot-accessor-58}{%
\ \ dot\isactrlsub N\isactrlsub a\isactrlsub m\isactrlsub e\isactrlsub s\isactrlsub p\isactrlsub a\isactrlsub c\isactrlsub e{\isasymD}{\isasymE}{\isasymS}{\isasymC}{\isasymR}{\isasymI}{\isasymP}{\isasymT}{\isasymI}{\isasymO}{\isasymN}{\isacharunderscore}{\kern0pt}def\ dot\isactrlsub N\isactrlsub a\isactrlsub m\isactrlsub e\isactrlsub s\isactrlsub p\isactrlsub a\isactrlsub c\isactrlsub e{\isasymD}{\isasymE}{\isasymS}{\isasymC}{\isasymR}{\isasymI}{\isasymP}{\isasymT}{\isasymI}{\isasymO}{\isasymN}{\isacharunderscore}{\kern0pt}at{\isacharunderscore}{\kern0pt}pre{\isacharunderscore}{\kern0pt}def\isanewline}%
\SNIP{lemmas:dot-accessor-59}{%
\ \ dot\isactrlsub N\isactrlsub a\isactrlsub m\isactrlsub e\isactrlsub s\isactrlsub p\isactrlsub a\isactrlsub c\isactrlsub e{\isasymP}{\isasymA}{\isasymR}{\isasymA}{\isasymM}{\isasymE}{\isasymT}{\isasymE}{\isasymR}{\isasymS}{\isacharunderscore}{\kern0pt}def\ dot\isactrlsub N\isactrlsub a\isactrlsub m\isactrlsub e\isactrlsub s\isactrlsub p\isactrlsub a\isactrlsub c\isactrlsub e{\isasymP}{\isasymA}{\isasymR}{\isasymA}{\isasymM}{\isasymE}{\isasymT}{\isasymE}{\isasymR}{\isasymS}{\isacharunderscore}{\kern0pt}at{\isacharunderscore}{\kern0pt}pre{\isacharunderscore}{\kern0pt}def\isanewline}%
\SNIP{lemmas:dot-accessor-60}{%
\ \ dot\isactrlsub N\isactrlsub u\isactrlsub m\isactrlsub e\isactrlsub r\isactrlsub i\isactrlsub c\isactrlsub P\isactrlsub a\isactrlsub r\isactrlsub a\isactrlsub m\isactrlsub e\isactrlsub t\isactrlsub e\isactrlsub r{\isasymI}{\isasymD}{\isacharunderscore}{\kern0pt}def\ dot\isactrlsub N\isactrlsub u\isactrlsub m\isactrlsub e\isactrlsub r\isactrlsub i\isactrlsub c\isactrlsub P\isactrlsub a\isactrlsub r\isactrlsub a\isactrlsub m\isactrlsub e\isactrlsub t\isactrlsub e\isactrlsub r{\isasymI}{\isasymD}{\isacharunderscore}{\kern0pt}at{\isacharunderscore}{\kern0pt}pre{\isacharunderscore}{\kern0pt}def\isanewline}%
\SNIP{lemmas:dot-accessor-61}{%
\ \ dot\isactrlsub N\isactrlsub u\isactrlsub m\isactrlsub e\isactrlsub r\isactrlsub i\isactrlsub c\isactrlsub P\isactrlsub a\isactrlsub r\isactrlsub a\isactrlsub m\isactrlsub e\isactrlsub t\isactrlsub e\isactrlsub r{\isasymN}{\isasymA}{\isasymM}{\isasymE}{\isacharunderscore}{\kern0pt}def\ dot\isactrlsub N\isactrlsub u\isactrlsub m\isactrlsub e\isactrlsub r\isactrlsub i\isactrlsub c\isactrlsub P\isactrlsub a\isactrlsub r\isactrlsub a\isactrlsub m\isactrlsub e\isactrlsub t\isactrlsub e\isactrlsub r{\isasymN}{\isasymA}{\isasymM}{\isasymE}{\isacharunderscore}{\kern0pt}at{\isacharunderscore}{\kern0pt}pre{\isacharunderscore}{\kern0pt}def\isanewline}%
\SNIP{lemmas:dot-accessor-62}{%
\ \ dot\isactrlsub N\isactrlsub u\isactrlsub m\isactrlsub e\isactrlsub r\isactrlsub i\isactrlsub c\isactrlsub P\isactrlsub a\isactrlsub r\isactrlsub a\isactrlsub m\isactrlsub e\isactrlsub t\isactrlsub e\isactrlsub r{\isasymD}{\isasymE}{\isasymS}{\isasymC}{\isasymR}{\isasymI}{\isasymP}{\isasymT}{\isasymI}{\isasymO}{\isasymN}{\isacharunderscore}{\kern0pt}def\ dot\isactrlsub N\isactrlsub u\isactrlsub m\isactrlsub e\isactrlsub r\isactrlsub i\isactrlsub c\isactrlsub P\isactrlsub a\isactrlsub r\isactrlsub a\isactrlsub m\isactrlsub e\isactrlsub t\isactrlsub e\isactrlsub r{\isasymD}{\isasymE}{\isasymS}{\isasymC}{\isasymR}{\isasymI}{\isasymP}{\isasymT}{\isasymI}{\isasymO}{\isasymN}{\isacharunderscore}{\kern0pt}at{\isacharunderscore}{\kern0pt}pre{\isacharunderscore}{\kern0pt}def\isanewline}%
\SNIP{lemmas:dot-accessor-63}{%
\ \ dot\isactrlsub N\isactrlsub u\isactrlsub m\isactrlsub e\isactrlsub r\isactrlsub i\isactrlsub c\isactrlsub P\isactrlsub a\isactrlsub r\isactrlsub a\isactrlsub m\isactrlsub e\isactrlsub t\isactrlsub e\isactrlsub r{\isasymV}{\isasymA}{\isasymL}{\isasymU}{\isasymE}{\isacharunderscore}{\kern0pt}def\ dot\isactrlsub N\isactrlsub u\isactrlsub m\isactrlsub e\isactrlsub r\isactrlsub i\isactrlsub c\isactrlsub P\isactrlsub a\isactrlsub r\isactrlsub a\isactrlsub m\isactrlsub e\isactrlsub t\isactrlsub e\isactrlsub r{\isasymV}{\isasymA}{\isasymL}{\isasymU}{\isasymE}{\isacharunderscore}{\kern0pt}at{\isacharunderscore}{\kern0pt}pre{\isacharunderscore}{\kern0pt}def\isanewline}%
\SNIP{lemmas:dot-accessor-64}{%
\ \ dot\isactrlsub N\isactrlsub u\isactrlsub m\isactrlsub e\isactrlsub r\isactrlsub i\isactrlsub c\isactrlsub P\isactrlsub a\isactrlsub r\isactrlsub a\isactrlsub m\isactrlsub e\isactrlsub t\isactrlsub e\isactrlsub r{\isasymU}{\isasymN}{\isasymI}{\isasymT}{\isacharunderscore}{\kern0pt}def\ dot\isactrlsub N\isactrlsub u\isactrlsub m\isactrlsub e\isactrlsub r\isactrlsub i\isactrlsub c\isactrlsub P\isactrlsub a\isactrlsub r\isactrlsub a\isactrlsub m\isactrlsub e\isactrlsub t\isactrlsub e\isactrlsub r{\isasymU}{\isasymN}{\isasymI}{\isasymT}{\isacharunderscore}{\kern0pt}at{\isacharunderscore}{\kern0pt}pre{\isacharunderscore}{\kern0pt}def\isanewline}%
\SNIP{lemmas:dot-accessor-65}{%
\ \ dot\isactrlsub S\isactrlsub t\isactrlsub r\isactrlsub i\isactrlsub n\isactrlsub g\isactrlsub P\isactrlsub a\isactrlsub r\isactrlsub a\isactrlsub m\isactrlsub e\isactrlsub t\isactrlsub e\isactrlsub r{\isasymI}{\isasymD}{\isacharunderscore}{\kern0pt}def\ dot\isactrlsub S\isactrlsub t\isactrlsub r\isactrlsub i\isactrlsub n\isactrlsub g\isactrlsub P\isactrlsub a\isactrlsub r\isactrlsub a\isactrlsub m\isactrlsub e\isactrlsub t\isactrlsub e\isactrlsub r{\isasymI}{\isasymD}{\isacharunderscore}{\kern0pt}at{\isacharunderscore}{\kern0pt}pre{\isacharunderscore}{\kern0pt}def\isanewline}%
\SNIP{lemmas:dot-accessor-66}{%
\ \ dot\isactrlsub S\isactrlsub t\isactrlsub r\isactrlsub i\isactrlsub n\isactrlsub g\isactrlsub P\isactrlsub a\isactrlsub r\isactrlsub a\isactrlsub m\isactrlsub e\isactrlsub t\isactrlsub e\isactrlsub r{\isasymN}{\isasymA}{\isasymM}{\isasymE}{\isacharunderscore}{\kern0pt}def\ dot\isactrlsub S\isactrlsub t\isactrlsub r\isactrlsub i\isactrlsub n\isactrlsub g\isactrlsub P\isactrlsub a\isactrlsub r\isactrlsub a\isactrlsub m\isactrlsub e\isactrlsub t\isactrlsub e\isactrlsub r{\isasymN}{\isasymA}{\isasymM}{\isasymE}{\isacharunderscore}{\kern0pt}at{\isacharunderscore}{\kern0pt}pre{\isacharunderscore}{\kern0pt}def\isanewline}%
\SNIP{lemmas:dot-accessor-67}{%
\ \ dot\isactrlsub S\isactrlsub t\isactrlsub r\isactrlsub i\isactrlsub n\isactrlsub g\isactrlsub P\isactrlsub a\isactrlsub r\isactrlsub a\isactrlsub m\isactrlsub e\isactrlsub t\isactrlsub e\isactrlsub r{\isasymD}{\isasymE}{\isasymS}{\isasymC}{\isasymR}{\isasymI}{\isasymP}{\isasymT}{\isasymI}{\isasymO}{\isasymN}{\isacharunderscore}{\kern0pt}def\ dot\isactrlsub S\isactrlsub t\isactrlsub r\isactrlsub i\isactrlsub n\isactrlsub g\isactrlsub P\isactrlsub a\isactrlsub r\isactrlsub a\isactrlsub m\isactrlsub e\isactrlsub t\isactrlsub e\isactrlsub r{\isasymD}{\isasymE}{\isasymS}{\isasymC}{\isasymR}{\isasymI}{\isasymP}{\isasymT}{\isasymI}{\isasymO}{\isasymN}{\isacharunderscore}{\kern0pt}at{\isacharunderscore}{\kern0pt}pre{\isacharunderscore}{\kern0pt}def\isanewline}%
\SNIP{lemmas:dot-accessor-68}{%
\ \ dot\isactrlsub S\isactrlsub t\isactrlsub r\isactrlsub i\isactrlsub n\isactrlsub g\isactrlsub P\isactrlsub a\isactrlsub r\isactrlsub a\isactrlsub m\isactrlsub e\isactrlsub t\isactrlsub e\isactrlsub r{\isasymV}{\isasymA}{\isasymL}{\isasymU}{\isasymE}{\isacharunderscore}{\kern0pt}def\ dot\isactrlsub S\isactrlsub t\isactrlsub r\isactrlsub i\isactrlsub n\isactrlsub g\isactrlsub P\isactrlsub a\isactrlsub r\isactrlsub a\isactrlsub m\isactrlsub e\isactrlsub t\isactrlsub e\isactrlsub r{\isasymV}{\isasymA}{\isasymL}{\isasymU}{\isasymE}{\isacharunderscore}{\kern0pt}at{\isacharunderscore}{\kern0pt}pre{\isacharunderscore}{\kern0pt}def\isanewline}%
\SNIP{lemmas:dot-accessor-69}{%
\ \ dot\isactrlsub S\isactrlsub t\isactrlsub r\isactrlsub i\isactrlsub n\isactrlsub g\isactrlsub P\isactrlsub a\isactrlsub r\isactrlsub a\isactrlsub m\isactrlsub e\isactrlsub t\isactrlsub e\isactrlsub r{\isasymU}{\isasymN}{\isasymI}{\isasymT}{\isacharunderscore}{\kern0pt}def\ dot\isactrlsub S\isactrlsub t\isactrlsub r\isactrlsub i\isactrlsub n\isactrlsub g\isactrlsub P\isactrlsub a\isactrlsub r\isactrlsub a\isactrlsub m\isactrlsub e\isactrlsub t\isactrlsub e\isactrlsub r{\isasymU}{\isasymN}{\isasymI}{\isasymT}{\isacharunderscore}{\kern0pt}at{\isacharunderscore}{\kern0pt}pre{\isacharunderscore}{\kern0pt}def\isanewline}%
\SNIP{lemmas:dot-accessor-70}{%
\ \ dot\isactrlsub B\isactrlsub o\isactrlsub o\isactrlsub l\isactrlsub e\isactrlsub a\isactrlsub n\isactrlsub P\isactrlsub a\isactrlsub r\isactrlsub a\isactrlsub m\isactrlsub e\isactrlsub t\isactrlsub e\isactrlsub r{\isasymI}{\isasymD}{\isacharunderscore}{\kern0pt}def\ dot\isactrlsub B\isactrlsub o\isactrlsub o\isactrlsub l\isactrlsub e\isactrlsub a\isactrlsub n\isactrlsub P\isactrlsub a\isactrlsub r\isactrlsub a\isactrlsub m\isactrlsub e\isactrlsub t\isactrlsub e\isactrlsub r{\isasymI}{\isasymD}{\isacharunderscore}{\kern0pt}at{\isacharunderscore}{\kern0pt}pre{\isacharunderscore}{\kern0pt}def\isanewline}%
\SNIP{lemmas:dot-accessor-71}{%
\ \ dot\isactrlsub B\isactrlsub o\isactrlsub o\isactrlsub l\isactrlsub e\isactrlsub a\isactrlsub n\isactrlsub P\isactrlsub a\isactrlsub r\isactrlsub a\isactrlsub m\isactrlsub e\isactrlsub t\isactrlsub e\isactrlsub r{\isasymN}{\isasymA}{\isasymM}{\isasymE}{\isacharunderscore}{\kern0pt}def\ dot\isactrlsub B\isactrlsub o\isactrlsub o\isactrlsub l\isactrlsub e\isactrlsub a\isactrlsub n\isactrlsub P\isactrlsub a\isactrlsub r\isactrlsub a\isactrlsub m\isactrlsub e\isactrlsub t\isactrlsub e\isactrlsub r{\isasymN}{\isasymA}{\isasymM}{\isasymE}{\isacharunderscore}{\kern0pt}at{\isacharunderscore}{\kern0pt}pre{\isacharunderscore}{\kern0pt}def\isanewline}%
\SNIP{lemmas:dot-accessor-72}{%
\ \ dot\isactrlsub B\isactrlsub o\isactrlsub o\isactrlsub l\isactrlsub e\isactrlsub a\isactrlsub n\isactrlsub P\isactrlsub a\isactrlsub r\isactrlsub a\isactrlsub m\isactrlsub e\isactrlsub t\isactrlsub e\isactrlsub r{\isasymD}{\isasymE}{\isasymS}{\isasymC}{\isasymR}{\isasymI}{\isasymP}{\isasymT}{\isasymI}{\isasymO}{\isasymN}{\isacharunderscore}{\kern0pt}def\ dot\isactrlsub B\isactrlsub o\isactrlsub o\isactrlsub l\isactrlsub e\isactrlsub a\isactrlsub n\isactrlsub P\isactrlsub a\isactrlsub r\isactrlsub a\isactrlsub m\isactrlsub e\isactrlsub t\isactrlsub e\isactrlsub r{\isasymD}{\isasymE}{\isasymS}{\isasymC}{\isasymR}{\isasymI}{\isasymP}{\isasymT}{\isasymI}{\isasymO}{\isasymN}{\isacharunderscore}{\kern0pt}at{\isacharunderscore}{\kern0pt}pre{\isacharunderscore}{\kern0pt}def\isanewline}%
\SNIP{lemmas:dot-accessor-73}{%
\ \ dot\isactrlsub B\isactrlsub o\isactrlsub o\isactrlsub l\isactrlsub e\isactrlsub a\isactrlsub n\isactrlsub P\isactrlsub a\isactrlsub r\isactrlsub a\isactrlsub m\isactrlsub e\isactrlsub t\isactrlsub e\isactrlsub r{\isasymV}{\isasymA}{\isasymL}{\isasymU}{\isasymE}{\isacharunderscore}{\kern0pt}def\ dot\isactrlsub B\isactrlsub o\isactrlsub o\isactrlsub l\isactrlsub e\isactrlsub a\isactrlsub n\isactrlsub P\isactrlsub a\isactrlsub r\isactrlsub a\isactrlsub m\isactrlsub e\isactrlsub t\isactrlsub e\isactrlsub r{\isasymV}{\isasymA}{\isasymL}{\isasymU}{\isasymE}{\isacharunderscore}{\kern0pt}at{\isacharunderscore}{\kern0pt}pre{\isacharunderscore}{\kern0pt}def\isanewline}%
\SNIP{lemmas:dot-accessor-74}{%
\ \ dot\isactrlsub C\isactrlsub A\isactrlsub D\isactrlsub {\isacharunderscore}{\kern0pt}\isactrlsub M\isactrlsub o\isactrlsub d\isactrlsub e\isactrlsub l{\isasymI}{\isasymD}{\isacharunderscore}{\kern0pt}def\ dot\isactrlsub C\isactrlsub A\isactrlsub D\isactrlsub {\isacharunderscore}{\kern0pt}\isactrlsub M\isactrlsub o\isactrlsub d\isactrlsub e\isactrlsub l{\isasymI}{\isasymD}{\isacharunderscore}{\kern0pt}at{\isacharunderscore}{\kern0pt}pre{\isacharunderscore}{\kern0pt}def\isanewline}%
\SNIP{lemmas:dot-accessor-75}{%
\ \ dot\isactrlsub C\isactrlsub A\isactrlsub D\isactrlsub {\isacharunderscore}{\kern0pt}\isactrlsub M\isactrlsub o\isactrlsub d\isactrlsub e\isactrlsub l{\isasymN}{\isasymA}{\isasymM}{\isasymE}{\isacharunderscore}{\kern0pt}def\ dot\isactrlsub C\isactrlsub A\isactrlsub D\isactrlsub {\isacharunderscore}{\kern0pt}\isactrlsub M\isactrlsub o\isactrlsub d\isactrlsub e\isactrlsub l{\isasymN}{\isasymA}{\isasymM}{\isasymE}{\isacharunderscore}{\kern0pt}at{\isacharunderscore}{\kern0pt}pre{\isacharunderscore}{\kern0pt}def\isanewline}%
\SNIP{lemmas:dot-accessor-76}{%
\ \ dot\isactrlsub C\isactrlsub A\isactrlsub D\isactrlsub {\isacharunderscore}{\kern0pt}\isactrlsub M\isactrlsub o\isactrlsub d\isactrlsub e\isactrlsub l{\isasymN}{\isasymA}{\isasymM}{\isasymE}{\isasymS}{\isasymP}{\isasymA}{\isasymC}{\isasymE}{\isasymS}{\isacharunderscore}{\kern0pt}def\ dot\isactrlsub C\isactrlsub A\isactrlsub D\isactrlsub {\isacharunderscore}{\kern0pt}\isactrlsub M\isactrlsub o\isactrlsub d\isactrlsub e\isactrlsub l{\isasymN}{\isasymA}{\isasymM}{\isasymE}{\isasymS}{\isasymP}{\isasymA}{\isasymC}{\isasymE}{\isasymS}{\isacharunderscore}{\kern0pt}at{\isacharunderscore}{\kern0pt}pre{\isacharunderscore}{\kern0pt}def\isanewline}%
\SNIP{lemmas:dot-accessor-77}{%
\ \ dot\isactrlsub B\isactrlsub r\isactrlsub a\isactrlsub k\isactrlsub e\isactrlsub S\isactrlsub y\isactrlsub s\isactrlsub t\isactrlsub e\isactrlsub m{\isasymS}{\isasymP}{\isasymE}{\isasymC}{\isasymI}{\isasymF}{\isasymI}{\isasymC}{\isasymA}{\isasymT}{\isasymI}{\isasymO}{\isasymN}{\isasymT}{\isasymY}{\isasymP}{\isasymE}{\isacharunderscore}{\kern0pt}def\ dot\isactrlsub B\isactrlsub r\isactrlsub a\isactrlsub k\isactrlsub e\isactrlsub S\isactrlsub y\isactrlsub s\isactrlsub t\isactrlsub e\isactrlsub m{\isasymS}{\isasymP}{\isasymE}{\isasymC}{\isasymI}{\isasymF}{\isasymI}{\isasymC}{\isasymA}{\isasymT}{\isasymI}{\isasymO}{\isasymN}{\isasymT}{\isasymY}{\isasymP}{\isasymE}{\isacharunderscore}{\kern0pt}at{\isacharunderscore}{\kern0pt}pre{\isacharunderscore}{\kern0pt}def\isanewline}%
\SNIP{lemmas:dot-accessor-78}{%
\ \ dot\isactrlsub B\isactrlsub r\isactrlsub a\isactrlsub k\isactrlsub e\isactrlsub S\isactrlsub y\isactrlsub s\isactrlsub t\isactrlsub e\isactrlsub m{\isasymI}{\isasymN}{\isasymS}{\isasymT}{\isasymA}{\isasymN}{\isasymC}{\isasymE}{\isasymN}{\isasymA}{\isasymM}{\isasymE}{\isacharunderscore}{\kern0pt}def\ dot\isactrlsub B\isactrlsub r\isactrlsub a\isactrlsub k\isactrlsub e\isactrlsub S\isactrlsub y\isactrlsub s\isactrlsub t\isactrlsub e\isactrlsub m{\isasymI}{\isasymN}{\isasymS}{\isasymT}{\isasymA}{\isasymN}{\isasymC}{\isasymE}{\isasymN}{\isasymA}{\isasymM}{\isasymE}{\isacharunderscore}{\kern0pt}at{\isacharunderscore}{\kern0pt}pre{\isacharunderscore}{\kern0pt}def\isanewline}%
\SNIP{lemmas:dot-accessor-79}{%
\ \ dot\isactrlsub B\isactrlsub r\isactrlsub a\isactrlsub k\isactrlsub e\isactrlsub S\isactrlsub y\isactrlsub s\isactrlsub t\isactrlsub e\isactrlsub m{\isasymB}{\isasymR}{\isasymA}{\isasymK}{\isasymE}{\isasymC}{\isasymO}{\isasymM}{\isasymP}{\isasymO}{\isasymN}{\isasymE}{\isasymN}{\isasymT}{\isasymS}{\isacharunderscore}{\kern0pt}def\ dot\isactrlsub B\isactrlsub r\isactrlsub a\isactrlsub k\isactrlsub e\isactrlsub S\isactrlsub y\isactrlsub s\isactrlsub t\isactrlsub e\isactrlsub m{\isasymB}{\isasymR}{\isasymA}{\isasymK}{\isasymE}{\isasymC}{\isasymO}{\isasymM}{\isasymP}{\isasymO}{\isasymN}{\isasymE}{\isasymN}{\isasymT}{\isasymS}{\isacharunderscore}{\kern0pt}at{\isacharunderscore}{\kern0pt}pre{\isacharunderscore}{\kern0pt}def}%
\SNIP{lemmas:--0}{%
\setisabellecontext{Brake{\isacharunderscore}{\kern0pt}System}%
\isakeywordONE{lemmas}\isamarkupfalse%
\ {\isacharbrackleft}{\kern0pt}simp{\isacharbrackright}{\kern0pt}\ {\isacharequal}{\kern0pt}\ eval{\isacharunderscore}{\kern0pt}extract{\isacharunderscore}{\kern0pt}def}%
\SNIP{lemma:cp-dotBrakeCaliper----------0}{%
\setisabellecontext{Brake{\isacharunderscore}{\kern0pt}System}%
\isakeywordONE{lemma}\isamarkupfalse%
\ cp{\isacharunderscore}{\kern0pt}dot\isactrlsub B\isactrlsub r\isactrlsub a\isactrlsub k\isactrlsub e\isactrlsub C\isactrlsub a\isactrlsub l\isactrlsub i\isactrlsub p\isactrlsub e\isactrlsub r{\isasymB}{\isasymR}{\isasymA}{\isasymK}{\isasymE}{\isasymP}{\isasymA}{\isasymD}{\isasymS}{\isacharcolon}{\kern0pt}\isanewline}%
\SNIP{lemma:cp-dotBrakeCaliper----------1}{%
\ \ \isakeywordTWO{fixes}\isanewline}%
\SNIP{lemma:cp-dotBrakeCaliper----------2}{%
\ \ \ \ X\ {\isacharcolon}{\kern0pt}{\isacharcolon}{\kern0pt}\ {\isachardoublequoteopen}BrakeCaliper{\isachardoublequoteclose}\ \isakeywordTWO{and}\isanewline}%
\SNIP{lemma:cp-dotBrakeCaliper----------3}{%
\ \ \ \ {\isasymtau}\ {\isacharcolon}{\kern0pt}{\isacharcolon}{\kern0pt}\ {\isachardoublequoteopen}{\isasymAA}\ st{\isachardoublequoteclose}\isanewline}%
\SNIP{lemma:cp-dotBrakeCaliper----------4}{%
\ \ \isakeywordTWO{shows}\ {\isachardoublequoteopen}{\isacharparenleft}{\kern0pt}{\isacharparenleft}{\kern0pt}X{\isacharparenright}{\kern0pt}{\isachardot}{\kern0pt}brakePads{\isacharparenright}{\kern0pt}\ {\isasymtau}\ {\isacharequal}{\kern0pt}\ {\isacharparenleft}{\kern0pt}{\isacharparenleft}{\kern0pt}{\isasymlambda}\ {\isacharunderscore}{\kern0pt}{\isachardot}{\kern0pt}\ X\ {\isasymtau}{\isacharparenright}{\kern0pt}{\isachardot}{\kern0pt}brakePads{\isacharparenright}{\kern0pt}\ {\isasymtau}{\isachardoublequoteclose}\isadelimproof
\endisadelimproof
\isanewline}%
\SNIP{lemma:cp-dotBrakeCaliper----------5}{%
\isadelimproof
\ \ \endisadelimproof
\isatagproof
\isakeywordONE{by}\isamarkupfalse%
\ {\isacharparenleft}{\kern0pt}simp\ add{\isacharcolon}{\kern0pt}\ dot{\isacharunderscore}{\kern0pt}accessor{\isacharparenright}{\kern0pt}\endisatagproof
\isadelimproof
\endisadelimproof
}%
\SNIP{lemma:cp-dotNamespace-----------0}{%
\setisabellecontext{Brake{\isacharunderscore}{\kern0pt}System}%
\isakeywordONE{lemma}\isamarkupfalse%
\ cp{\isacharunderscore}{\kern0pt}dot\isactrlsub N\isactrlsub a\isactrlsub m\isactrlsub e\isactrlsub s\isactrlsub p\isactrlsub a\isactrlsub c\isactrlsub e{\isasymP}{\isasymA}{\isasymR}{\isasymA}{\isasymM}{\isasymE}{\isasymT}{\isasymE}{\isasymR}{\isasymS}{\isacharcolon}{\kern0pt}\isanewline}%
\SNIP{lemma:cp-dotNamespace-----------1}{%
\ \ \isakeywordTWO{fixes}\isanewline}%
\SNIP{lemma:cp-dotNamespace-----------2}{%
\ \ \ \ X\ {\isacharcolon}{\kern0pt}{\isacharcolon}{\kern0pt}\ {\isachardoublequoteopen}Namespace{\isachardoublequoteclose}\ \isakeywordTWO{and}\isanewline}%
\SNIP{lemma:cp-dotNamespace-----------3}{%
\ \ \ \ {\isasymtau}\ {\isacharcolon}{\kern0pt}{\isacharcolon}{\kern0pt}\ {\isachardoublequoteopen}{\isasymAA}\ st{\isachardoublequoteclose}\isanewline}%
\SNIP{lemma:cp-dotNamespace-----------4}{%
\ \ \isakeywordTWO{shows}\ {\isachardoublequoteopen}{\isacharparenleft}{\kern0pt}{\isacharparenleft}{\kern0pt}X{\isacharparenright}{\kern0pt}{\isachardot}{\kern0pt}parameters{\isacharparenright}{\kern0pt}\ {\isasymtau}\ {\isacharequal}{\kern0pt}\ {\isacharparenleft}{\kern0pt}{\isacharparenleft}{\kern0pt}{\isasymlambda}\ {\isacharparenleft}{\kern0pt}{\isacharunderscore}{\kern0pt}{\isacharcolon}{\kern0pt}{\isacharcolon}{\kern0pt}{\isasymAA}\ st{\isacharparenright}{\kern0pt}{\isachardot}{\kern0pt}\ X\ {\isasymtau}{\isacharparenright}{\kern0pt}{\isachardot}{\kern0pt}parameters{\isacharparenright}{\kern0pt}\ {\isasymtau}{\isachardoublequoteclose}\isadelimproof
\endisadelimproof
\isanewline}%
\SNIP{lemma:cp-dotNamespace-----------5}{%
\isadelimproof
\ \ \endisadelimproof
\isatagproof
\isakeywordONE{by}\isamarkupfalse%
\ {\isacharparenleft}{\kern0pt}simp\ add{\isacharcolon}{\kern0pt}\ dot{\isacharunderscore}{\kern0pt}accessor{\isacharparenright}{\kern0pt}\endisatagproof
\isadelimproof
\endisadelimproof
}%
\SNIP{lemma:cp-dotBrakeCaliper----------at-pre-0}{%
\setisabellecontext{Brake{\isacharunderscore}{\kern0pt}System}%
\isakeywordONE{lemma}\isamarkupfalse%
\ cp{\isacharunderscore}{\kern0pt}dot\isactrlsub B\isactrlsub r\isactrlsub a\isactrlsub k\isactrlsub e\isactrlsub C\isactrlsub a\isactrlsub l\isactrlsub i\isactrlsub p\isactrlsub e\isactrlsub r{\isasymB}{\isasymR}{\isasymA}{\isasymK}{\isasymE}{\isasymP}{\isasymA}{\isasymD}{\isasymS}{\isacharunderscore}{\kern0pt}at{\isacharunderscore}{\kern0pt}pre{\isacharcolon}{\kern0pt}\isanewline}%
\SNIP{lemma:cp-dotBrakeCaliper----------at-pre-1}{%
\ \ \isakeywordTWO{fixes}\isanewline}%
\SNIP{lemma:cp-dotBrakeCaliper----------at-pre-2}{%
\ \ \ \ X\ {\isacharcolon}{\kern0pt}{\isacharcolon}{\kern0pt}\ {\isachardoublequoteopen}BrakeCaliper{\isachardoublequoteclose}\ \isakeywordTWO{and}\isanewline}%
\SNIP{lemma:cp-dotBrakeCaliper----------at-pre-3}{%
\ \ \ \ {\isasymtau}\ {\isacharcolon}{\kern0pt}{\isacharcolon}{\kern0pt}\ {\isachardoublequoteopen}{\isasymAA}\ st{\isachardoublequoteclose}\isanewline}%
\SNIP{lemma:cp-dotBrakeCaliper----------at-pre-4}{%
\ \ \isakeywordTWO{shows}\ {\isachardoublequoteopen}{\isacharparenleft}{\kern0pt}{\isacharparenleft}{\kern0pt}X{\isacharparenright}{\kern0pt}{\isachardot}{\kern0pt}brakePads{\isacharat}{\kern0pt}pre{\isacharparenright}{\kern0pt}\ {\isasymtau}\ {\isacharequal}{\kern0pt}\ {\isacharparenleft}{\kern0pt}{\isacharparenleft}{\kern0pt}{\isasymlambda}\ {\isacharunderscore}{\kern0pt}{\isachardot}{\kern0pt}\ X\ {\isasymtau}{\isacharparenright}{\kern0pt}{\isachardot}{\kern0pt}brakePads{\isacharat}{\kern0pt}pre{\isacharparenright}{\kern0pt}\ {\isasymtau}{\isachardoublequoteclose}\isadelimproof
\endisadelimproof
\isanewline}%
\SNIP{lemma:cp-dotBrakeCaliper----------at-pre-5}{%
\isadelimproof
\ \ \endisadelimproof
\isatagproof
\isakeywordONE{by}\isamarkupfalse%
\ {\isacharparenleft}{\kern0pt}simp\ add{\isacharcolon}{\kern0pt}\ dot{\isacharunderscore}{\kern0pt}accessor{\isacharparenright}{\kern0pt}\endisatagproof
\isadelimproof
\endisadelimproof
}%
\SNIP{lemma:cp-dotNamespace-----------at-pre-0}{%
\setisabellecontext{Brake{\isacharunderscore}{\kern0pt}System}%
\isakeywordONE{lemma}\isamarkupfalse%
\ cp{\isacharunderscore}{\kern0pt}dot\isactrlsub N\isactrlsub a\isactrlsub m\isactrlsub e\isactrlsub s\isactrlsub p\isactrlsub a\isactrlsub c\isactrlsub e{\isasymP}{\isasymA}{\isasymR}{\isasymA}{\isasymM}{\isasymE}{\isasymT}{\isasymE}{\isasymR}{\isasymS}{\isacharunderscore}{\kern0pt}at{\isacharunderscore}{\kern0pt}pre{\isacharcolon}{\kern0pt}\isanewline}%
\SNIP{lemma:cp-dotNamespace-----------at-pre-1}{%
\ \ \isakeywordTWO{fixes}\isanewline}%
\SNIP{lemma:cp-dotNamespace-----------at-pre-2}{%
\ \ \ \ X\ {\isacharcolon}{\kern0pt}{\isacharcolon}{\kern0pt}\ {\isachardoublequoteopen}Namespace{\isachardoublequoteclose}\ \isakeywordTWO{and}\isanewline}%
\SNIP{lemma:cp-dotNamespace-----------at-pre-3}{%
\ \ \ \ {\isasymtau}\ {\isacharcolon}{\kern0pt}{\isacharcolon}{\kern0pt}\ {\isachardoublequoteopen}{\isasymAA}\ st{\isachardoublequoteclose}\isanewline}%
\SNIP{lemma:cp-dotNamespace-----------at-pre-4}{%
\ \ \isakeywordTWO{shows}\ {\isachardoublequoteopen}{\isacharparenleft}{\kern0pt}{\isacharparenleft}{\kern0pt}X{\isacharparenright}{\kern0pt}{\isachardot}{\kern0pt}parameters{\isacharat}{\kern0pt}pre{\isacharparenright}{\kern0pt}\ {\isasymtau}\ {\isacharequal}{\kern0pt}\ {\isacharparenleft}{\kern0pt}{\isacharparenleft}{\kern0pt}{\isasymlambda}\ {\isacharparenleft}{\kern0pt}{\isacharunderscore}{\kern0pt}{\isacharcolon}{\kern0pt}{\isacharcolon}{\kern0pt}{\isasymAA}\ st{\isacharparenright}{\kern0pt}{\isachardot}{\kern0pt}\ X\ {\isasymtau}{\isacharparenright}{\kern0pt}{\isachardot}{\kern0pt}parameters{\isacharat}{\kern0pt}pre{\isacharparenright}{\kern0pt}\ {\isasymtau}{\isachardoublequoteclose}\isadelimproof
\endisadelimproof
\isanewline}%
\SNIP{lemma:cp-dotNamespace-----------at-pre-5}{%
\isadelimproof
\ \ \endisadelimproof
\isatagproof
\isakeywordONE{by}\isamarkupfalse%
\ {\isacharparenleft}{\kern0pt}simp\ add{\isacharcolon}{\kern0pt}\ dot{\isacharunderscore}{\kern0pt}accessor{\isacharparenright}{\kern0pt}\endisatagproof
\isadelimproof
\endisadelimproof
}%
\SNIP{lemmas:cp-dotBrakeCaliper----------I-0}{%
\setisabellecontext{Brake{\isacharunderscore}{\kern0pt}System}%
\isakeywordONE{lemmas}\isamarkupfalse%
\ cp{\isacharunderscore}{\kern0pt}dot\isactrlsub B\isactrlsub r\isactrlsub a\isactrlsub k\isactrlsub e\isactrlsub C\isactrlsub a\isactrlsub l\isactrlsub i\isactrlsub p\isactrlsub e\isactrlsub r{\isasymB}{\isasymR}{\isasymA}{\isasymK}{\isasymE}{\isasymP}{\isasymA}{\isasymD}{\isasymS}{\isacharunderscore}{\kern0pt}I\ {\isacharbrackleft}{\kern0pt}simp{\isacharcomma}{\kern0pt}\ intro{\isacharbang}{\kern0pt}{\isacharbrackright}{\kern0pt}{\isacharequal}{\kern0pt}\isanewline}%
\SNIP{lemmas:cp-dotBrakeCaliper----------I-1}{%
\ \ cp{\isacharunderscore}{\kern0pt}dot\isactrlsub B\isactrlsub r\isactrlsub a\isactrlsub k\isactrlsub e\isactrlsub C\isactrlsub a\isactrlsub l\isactrlsub i\isactrlsub p\isactrlsub e\isactrlsub r{\isasymB}{\isasymR}{\isasymA}{\isasymK}{\isasymE}{\isasymP}{\isasymA}{\isasymD}{\isasymS}{\isacharbrackleft}{\kern0pt}THEN\ allI\ {\isacharbrackleft}{\kern0pt}THEN\ allI{\isacharbrackright}{\kern0pt}{\isacharcomma}{\kern0pt}\isanewline}%
\SNIP{lemmas:cp-dotBrakeCaliper----------I-2}{%
\ \ \ \ \ \ \ \ \ \ \ \ of\ {\isachardoublequoteopen}{\isasymlambda}\ {\isacharparenleft}{\kern0pt}X{\isacharcolon}{\kern0pt}{\isacharcolon}{\kern0pt}BrakeCaliper{\isacharparenright}{\kern0pt}\ {\isacharparenleft}{\kern0pt}{\isacharunderscore}{\kern0pt}{\isacharcolon}{\kern0pt}{\isacharcolon}{\kern0pt}{\isasymAA}\ st{\isacharparenright}{\kern0pt}{\isachardot}{\kern0pt}\ X{\isachardoublequoteclose}\isanewline}%
\SNIP{lemmas:cp-dotBrakeCaliper----------I-3}{%
\ \ \ \ \ \ \ \ \ \ \ \ \ \ \ \ {\isachardoublequoteopen}{\isasymlambda}\ {\isacharparenleft}{\kern0pt}{\isacharunderscore}{\kern0pt}{\isacharcolon}{\kern0pt}{\isacharcolon}{\kern0pt}BrakeCaliper{\isacharparenright}{\kern0pt}\ {\isacharparenleft}{\kern0pt}{\isasymtau}{\isacharcolon}{\kern0pt}{\isacharcolon}{\kern0pt}{\isasymAA}\ st{\isacharparenright}{\kern0pt}{\isachardot}{\kern0pt}\ {\isasymtau}{\isachardoublequoteclose}{\isacharcomma}{\kern0pt}\ THEN\ cpI{\isadigit{1}}{\isacharbrackright}{\kern0pt}}%
\SNIP{lemmas:cp-dotBrakeCaliper----------at-pre-I-0}{%
\setisabellecontext{Brake{\isacharunderscore}{\kern0pt}System}%
\isakeywordONE{lemmas}\isamarkupfalse%
\ cp{\isacharunderscore}{\kern0pt}dot\isactrlsub B\isactrlsub r\isactrlsub a\isactrlsub k\isactrlsub e\isactrlsub C\isactrlsub a\isactrlsub l\isactrlsub i\isactrlsub p\isactrlsub e\isactrlsub r{\isasymB}{\isasymR}{\isasymA}{\isasymK}{\isasymE}{\isasymP}{\isasymA}{\isasymD}{\isasymS}{\isacharunderscore}{\kern0pt}at{\isacharunderscore}{\kern0pt}pre{\isacharunderscore}{\kern0pt}I\ {\isacharbrackleft}{\kern0pt}simp{\isacharcomma}{\kern0pt}\ intro{\isacharbang}{\kern0pt}{\isacharbrackright}{\kern0pt}{\isacharequal}{\kern0pt}\isanewline}%
\SNIP{lemmas:cp-dotBrakeCaliper----------at-pre-I-1}{%
\ \ cp{\isacharunderscore}{\kern0pt}dot\isactrlsub B\isactrlsub r\isactrlsub a\isactrlsub k\isactrlsub e\isactrlsub C\isactrlsub a\isactrlsub l\isactrlsub i\isactrlsub p\isactrlsub e\isactrlsub r{\isasymB}{\isasymR}{\isasymA}{\isasymK}{\isasymE}{\isasymP}{\isasymA}{\isasymD}{\isasymS}{\isacharunderscore}{\kern0pt}at{\isacharunderscore}{\kern0pt}pre{\isacharbrackleft}{\kern0pt}THEN\ allI\ {\isacharbrackleft}{\kern0pt}THEN\ allI{\isacharbrackright}{\kern0pt}{\isacharcomma}{\kern0pt}\isanewline}%
\SNIP{lemmas:cp-dotBrakeCaliper----------at-pre-I-2}{%
\ \ \ \ \ \ \ \ \ \ \ \ of\ {\isachardoublequoteopen}{\isasymlambda}\ {\isacharparenleft}{\kern0pt}X{\isacharcolon}{\kern0pt}{\isacharcolon}{\kern0pt}BrakeCaliper{\isacharparenright}{\kern0pt}\ {\isacharparenleft}{\kern0pt}{\isacharunderscore}{\kern0pt}{\isacharcolon}{\kern0pt}{\isacharcolon}{\kern0pt}{\isasymAA}\ st{\isacharparenright}{\kern0pt}{\isachardot}{\kern0pt}\ X{\isachardoublequoteclose}\isanewline}%
\SNIP{lemmas:cp-dotBrakeCaliper----------at-pre-I-3}{%
\ \ \ \ \ \ \ \ \ \ \ \ \ \ \ \ {\isachardoublequoteopen}{\isasymlambda}\ {\isacharparenleft}{\kern0pt}{\isacharunderscore}{\kern0pt}{\isacharcolon}{\kern0pt}{\isacharcolon}{\kern0pt}BrakeCaliper{\isacharparenright}{\kern0pt}\ {\isacharparenleft}{\kern0pt}{\isasymtau}{\isacharcolon}{\kern0pt}{\isacharcolon}{\kern0pt}{\isasymAA}\ st{\isacharparenright}{\kern0pt}{\isachardot}{\kern0pt}\ {\isasymtau}{\isachardoublequoteclose}{\isacharcomma}{\kern0pt}\ THEN\ cpI{\isadigit{1}}{\isacharbrackright}{\kern0pt}}%
\SNIP{lemmas:cp-dotNamespace-----------I-0}{%
\setisabellecontext{Brake{\isacharunderscore}{\kern0pt}System}%
\isakeywordONE{lemmas}\isamarkupfalse%
\ cp{\isacharunderscore}{\kern0pt}dot\isactrlsub N\isactrlsub a\isactrlsub m\isactrlsub e\isactrlsub s\isactrlsub p\isactrlsub a\isactrlsub c\isactrlsub e{\isasymP}{\isasymA}{\isasymR}{\isasymA}{\isasymM}{\isasymE}{\isasymT}{\isasymE}{\isasymR}{\isasymS}{\isacharunderscore}{\kern0pt}I\ {\isacharbrackleft}{\kern0pt}simp{\isacharcomma}{\kern0pt}\ intro{\isacharbang}{\kern0pt}{\isacharbrackright}{\kern0pt}{\isacharequal}{\kern0pt}\isanewline}%
\SNIP{lemmas:cp-dotNamespace-----------I-1}{%
\ \ cp{\isacharunderscore}{\kern0pt}dot\isactrlsub N\isactrlsub a\isactrlsub m\isactrlsub e\isactrlsub s\isactrlsub p\isactrlsub a\isactrlsub c\isactrlsub e{\isasymP}{\isasymA}{\isasymR}{\isasymA}{\isasymM}{\isasymE}{\isasymT}{\isasymE}{\isasymR}{\isasymS}{\isacharbrackleft}{\kern0pt}THEN\ allI\ {\isacharbrackleft}{\kern0pt}THEN\ allI{\isacharbrackright}{\kern0pt}{\isacharcomma}{\kern0pt}\isanewline}%
\SNIP{lemmas:cp-dotNamespace-----------I-2}{%
\ \ \ \ \ \ \ \ \ \ \ \ of\ {\isachardoublequoteopen}{\isasymlambda}\ {\isacharparenleft}{\kern0pt}X{\isacharcolon}{\kern0pt}{\isacharcolon}{\kern0pt}Namespace{\isacharparenright}{\kern0pt}\ {\isacharparenleft}{\kern0pt}{\isacharunderscore}{\kern0pt}{\isacharcolon}{\kern0pt}{\isacharcolon}{\kern0pt}{\isasymAA}\ st{\isacharparenright}{\kern0pt}{\isachardot}{\kern0pt}\ X{\isachardoublequoteclose}\isanewline}%
\SNIP{lemmas:cp-dotNamespace-----------I-3}{%
\ \ \ \ \ \ \ \ \ \ \ \ \ \ \ \ {\isachardoublequoteopen}{\isasymlambda}\ {\isacharparenleft}{\kern0pt}{\isacharunderscore}{\kern0pt}{\isacharcolon}{\kern0pt}{\isacharcolon}{\kern0pt}Namespace{\isacharparenright}{\kern0pt}\ {\isacharparenleft}{\kern0pt}{\isasymtau}{\isacharcolon}{\kern0pt}{\isacharcolon}{\kern0pt}{\isasymAA}\ st{\isacharparenright}{\kern0pt}{\isachardot}{\kern0pt}\ {\isasymtau}{\isachardoublequoteclose}{\isacharcomma}{\kern0pt}\ THEN\ cpI{\isadigit{1}}{\isacharbrackright}{\kern0pt}}%
\SNIP{lemmas:cp-dotNamespace-----------at-pre-I-0}{%
\setisabellecontext{Brake{\isacharunderscore}{\kern0pt}System}%
\isakeywordONE{lemmas}\isamarkupfalse%
\ cp{\isacharunderscore}{\kern0pt}dot\isactrlsub N\isactrlsub a\isactrlsub m\isactrlsub e\isactrlsub s\isactrlsub p\isactrlsub a\isactrlsub c\isactrlsub e{\isasymP}{\isasymA}{\isasymR}{\isasymA}{\isasymM}{\isasymE}{\isasymT}{\isasymE}{\isasymR}{\isasymS}{\isacharunderscore}{\kern0pt}at{\isacharunderscore}{\kern0pt}pre{\isacharunderscore}{\kern0pt}I\ {\isacharbrackleft}{\kern0pt}simp{\isacharcomma}{\kern0pt}\ intro{\isacharbang}{\kern0pt}{\isacharbrackright}{\kern0pt}{\isacharequal}{\kern0pt}\isanewline}%
\SNIP{lemmas:cp-dotNamespace-----------at-pre-I-1}{%
\ \ cp{\isacharunderscore}{\kern0pt}dot\isactrlsub N\isactrlsub a\isactrlsub m\isactrlsub e\isactrlsub s\isactrlsub p\isactrlsub a\isactrlsub c\isactrlsub e{\isasymP}{\isasymA}{\isasymR}{\isasymA}{\isasymM}{\isasymE}{\isasymT}{\isasymE}{\isasymR}{\isasymS}{\isacharunderscore}{\kern0pt}at{\isacharunderscore}{\kern0pt}pre{\isacharbrackleft}{\kern0pt}THEN\ allI\ {\isacharbrackleft}{\kern0pt}THEN\ allI{\isacharbrackright}{\kern0pt}{\isacharcomma}{\kern0pt}\isanewline}%
\SNIP{lemmas:cp-dotNamespace-----------at-pre-I-2}{%
\ \ \ \ \ \ \ \ \ \ \ \ of\ {\isachardoublequoteopen}{\isasymlambda}\ {\isacharparenleft}{\kern0pt}X{\isacharcolon}{\kern0pt}{\isacharcolon}{\kern0pt}Namespace{\isacharparenright}{\kern0pt}\ {\isacharparenleft}{\kern0pt}{\isacharunderscore}{\kern0pt}{\isacharcolon}{\kern0pt}{\isacharcolon}{\kern0pt}{\isasymAA}\ st{\isacharparenright}{\kern0pt}{\isachardot}{\kern0pt}\ X{\isachardoublequoteclose}\isanewline}%
\SNIP{lemmas:cp-dotNamespace-----------at-pre-I-3}{%
\ \ \ \ \ \ \ \ \ \ \ \ \ \ \ \ {\isachardoublequoteopen}{\isasymlambda}\ {\isacharparenleft}{\kern0pt}{\isacharunderscore}{\kern0pt}{\isacharcolon}{\kern0pt}{\isacharcolon}{\kern0pt}Namespace{\isacharparenright}{\kern0pt}\ {\isacharparenleft}{\kern0pt}{\isasymtau}{\isacharcolon}{\kern0pt}{\isacharcolon}{\kern0pt}{\isasymAA}\ st{\isacharparenright}{\kern0pt}{\isachardot}{\kern0pt}\ {\isasymtau}{\isachardoublequoteclose}{\isacharcomma}{\kern0pt}\ THEN\ cpI{\isadigit{1}}{\isacharbrackright}{\kern0pt}}%
\SNIP{lemma:cp-dotCAD-Model-----------0}{%
\setisabellecontext{Brake{\isacharunderscore}{\kern0pt}System}%
\isakeywordONE{lemma}\isamarkupfalse%
\ cp{\isacharunderscore}{\kern0pt}dot\isactrlsub C\isactrlsub A\isactrlsub D\isactrlsub {\isacharunderscore}{\kern0pt}\isactrlsub M\isactrlsub o\isactrlsub d\isactrlsub e\isactrlsub l{\isasymN}{\isasymA}{\isasymM}{\isasymE}{\isasymS}{\isasymP}{\isasymA}{\isasymC}{\isasymE}{\isasymS}{\isacharcolon}{\kern0pt}\isanewline}%
\SNIP{lemma:cp-dotCAD-Model-----------1}{%
\ \ \isakeywordTWO{fixes}\isanewline}%
\SNIP{lemma:cp-dotCAD-Model-----------2}{%
\ \ \ \ X\ {\isacharcolon}{\kern0pt}{\isacharcolon}{\kern0pt}\ {\isachardoublequoteopen}CAD{\isacharunderscore}{\kern0pt}Model{\isachardoublequoteclose}\ \isakeywordTWO{and}\isanewline}%
\SNIP{lemma:cp-dotCAD-Model-----------3}{%
\ \ \ \ {\isasymtau}\ {\isacharcolon}{\kern0pt}{\isacharcolon}{\kern0pt}\ {\isachardoublequoteopen}{\isasymAA}\ st{\isachardoublequoteclose}\isanewline}%
\SNIP{lemma:cp-dotCAD-Model-----------4}{%
\ \ \isakeywordTWO{shows}\ {\isachardoublequoteopen}{\isacharparenleft}{\kern0pt}{\isacharparenleft}{\kern0pt}X{\isacharparenright}{\kern0pt}{\isachardot}{\kern0pt}namespaces{\isacharparenright}{\kern0pt}\ {\isasymtau}\ {\isacharequal}{\kern0pt}\ {\isacharparenleft}{\kern0pt}{\isacharparenleft}{\kern0pt}{\isasymlambda}\ {\isacharunderscore}{\kern0pt}{\isachardot}{\kern0pt}\ X\ {\isasymtau}{\isacharparenright}{\kern0pt}{\isachardot}{\kern0pt}namespaces{\isacharparenright}{\kern0pt}\ {\isasymtau}{\isachardoublequoteclose}\isadelimproof
\endisadelimproof
\isanewline}%
\SNIP{lemma:cp-dotCAD-Model-----------5}{%
\isadelimproof
\ \ \endisadelimproof
\isatagproof
\isakeywordONE{by}\isamarkupfalse%
\ {\isacharparenleft}{\kern0pt}simp\ add{\isacharcolon}{\kern0pt}\ dot{\isacharunderscore}{\kern0pt}accessor{\isacharparenright}{\kern0pt}\endisatagproof
\isadelimproof
\endisadelimproof
}%
\SNIP{lemma:cp-dotBrakeSystem----------------0}{%
\setisabellecontext{Brake{\isacharunderscore}{\kern0pt}System}%
\isakeywordONE{lemma}\isamarkupfalse%
\ cp{\isacharunderscore}{\kern0pt}dot\isactrlsub B\isactrlsub r\isactrlsub a\isactrlsub k\isactrlsub e\isactrlsub S\isactrlsub y\isactrlsub s\isactrlsub t\isactrlsub e\isactrlsub m{\isasymB}{\isasymR}{\isasymA}{\isasymK}{\isasymE}{\isasymC}{\isasymO}{\isasymM}{\isasymP}{\isasymO}{\isasymN}{\isasymE}{\isasymN}{\isasymT}{\isasymS}{\isacharcolon}{\kern0pt}\isanewline}%
\SNIP{lemma:cp-dotBrakeSystem----------------1}{%
\ \ \isakeywordTWO{fixes}\isanewline}%
\SNIP{lemma:cp-dotBrakeSystem----------------2}{%
\ \ \ \ X\ {\isacharcolon}{\kern0pt}{\isacharcolon}{\kern0pt}\ {\isachardoublequoteopen}BrakeSystem{\isachardoublequoteclose}\ \isakeywordTWO{and}\isanewline}%
\SNIP{lemma:cp-dotBrakeSystem----------------3}{%
\ \ \ \ {\isasymtau}\ {\isacharcolon}{\kern0pt}{\isacharcolon}{\kern0pt}\ {\isachardoublequoteopen}{\isasymAA}\ st{\isachardoublequoteclose}\isanewline}%
\SNIP{lemma:cp-dotBrakeSystem----------------4}{%
\ \ \isakeywordTWO{shows}\ {\isachardoublequoteopen}{\isacharparenleft}{\kern0pt}{\isacharparenleft}{\kern0pt}X{\isacharparenright}{\kern0pt}{\isachardot}{\kern0pt}brakeComponents{\isacharparenright}{\kern0pt}\ {\isasymtau}\ {\isacharequal}{\kern0pt}\ {\isacharparenleft}{\kern0pt}{\isacharparenleft}{\kern0pt}{\isasymlambda}\ {\isacharparenleft}{\kern0pt}{\isacharunderscore}{\kern0pt}{\isacharcolon}{\kern0pt}{\isacharcolon}{\kern0pt}{\isasymAA}\ st{\isacharparenright}{\kern0pt}{\isachardot}{\kern0pt}\ X\ {\isasymtau}{\isacharparenright}{\kern0pt}{\isachardot}{\kern0pt}brakeComponents{\isacharparenright}{\kern0pt}\ {\isasymtau}{\isachardoublequoteclose}\isadelimproof
\endisadelimproof
\isanewline}%
\SNIP{lemma:cp-dotBrakeSystem----------------5}{%
\isadelimproof
\ \ \endisadelimproof
\isatagproof
\isakeywordONE{by}\isamarkupfalse%
\ {\isacharparenleft}{\kern0pt}simp\ add{\isacharcolon}{\kern0pt}\ dot{\isacharunderscore}{\kern0pt}accessor{\isacharparenright}{\kern0pt}\endisatagproof
\isadelimproof
\endisadelimproof
}%
\SNIP{lemma:cp-dotCAD-Model-----------at-pre-0}{%
\setisabellecontext{Brake{\isacharunderscore}{\kern0pt}System}%
\isakeywordONE{lemma}\isamarkupfalse%
\ cp{\isacharunderscore}{\kern0pt}dot\isactrlsub C\isactrlsub A\isactrlsub D\isactrlsub {\isacharunderscore}{\kern0pt}\isactrlsub M\isactrlsub o\isactrlsub d\isactrlsub e\isactrlsub l{\isasymN}{\isasymA}{\isasymM}{\isasymE}{\isasymS}{\isasymP}{\isasymA}{\isasymC}{\isasymE}{\isasymS}{\isacharunderscore}{\kern0pt}at{\isacharunderscore}{\kern0pt}pre{\isacharcolon}{\kern0pt}\isanewline}%
\SNIP{lemma:cp-dotCAD-Model-----------at-pre-1}{%
\ \ \isakeywordTWO{fixes}\isanewline}%
\SNIP{lemma:cp-dotCAD-Model-----------at-pre-2}{%
\ \ \ \ X\ {\isacharcolon}{\kern0pt}{\isacharcolon}{\kern0pt}\ {\isachardoublequoteopen}CAD{\isacharunderscore}{\kern0pt}Model{\isachardoublequoteclose}\ \isakeywordTWO{and}\isanewline}%
\SNIP{lemma:cp-dotCAD-Model-----------at-pre-3}{%
\ \ \ \ {\isasymtau}\ {\isacharcolon}{\kern0pt}{\isacharcolon}{\kern0pt}\ {\isachardoublequoteopen}{\isasymAA}\ st{\isachardoublequoteclose}\isanewline}%
\SNIP{lemma:cp-dotCAD-Model-----------at-pre-4}{%
\ \ \isakeywordTWO{shows}\ {\isachardoublequoteopen}{\isacharparenleft}{\kern0pt}{\isacharparenleft}{\kern0pt}X{\isacharparenright}{\kern0pt}{\isachardot}{\kern0pt}namespaces{\isacharat}{\kern0pt}pre{\isacharparenright}{\kern0pt}\ {\isasymtau}\ {\isacharequal}{\kern0pt}\ {\isacharparenleft}{\kern0pt}{\isacharparenleft}{\kern0pt}{\isasymlambda}\ {\isacharunderscore}{\kern0pt}{\isachardot}{\kern0pt}\ X\ {\isasymtau}{\isacharparenright}{\kern0pt}{\isachardot}{\kern0pt}namespaces{\isacharat}{\kern0pt}pre{\isacharparenright}{\kern0pt}\ {\isasymtau}{\isachardoublequoteclose}\isadelimproof
\endisadelimproof
\isanewline}%
\SNIP{lemma:cp-dotCAD-Model-----------at-pre-5}{%
\isadelimproof
\ \ \endisadelimproof
\isatagproof
\isakeywordONE{by}\isamarkupfalse%
\ {\isacharparenleft}{\kern0pt}simp\ add{\isacharcolon}{\kern0pt}\ dot{\isacharunderscore}{\kern0pt}accessor{\isacharparenright}{\kern0pt}\endisatagproof
\isadelimproof
\endisadelimproof
}%
\SNIP{lemma:cp-dotBrakeSystem----------------at-pre-0}{%
\setisabellecontext{Brake{\isacharunderscore}{\kern0pt}System}%
\isakeywordONE{lemma}\isamarkupfalse%
\ cp{\isacharunderscore}{\kern0pt}dot\isactrlsub B\isactrlsub r\isactrlsub a\isactrlsub k\isactrlsub e\isactrlsub S\isactrlsub y\isactrlsub s\isactrlsub t\isactrlsub e\isactrlsub m{\isasymB}{\isasymR}{\isasymA}{\isasymK}{\isasymE}{\isasymC}{\isasymO}{\isasymM}{\isasymP}{\isasymO}{\isasymN}{\isasymE}{\isasymN}{\isasymT}{\isasymS}{\isacharunderscore}{\kern0pt}at{\isacharunderscore}{\kern0pt}pre{\isacharcolon}{\kern0pt}\isanewline}%
\SNIP{lemma:cp-dotBrakeSystem----------------at-pre-1}{%
\ \ \isakeywordTWO{fixes}\isanewline}%
\SNIP{lemma:cp-dotBrakeSystem----------------at-pre-2}{%
\ \ \ \ X\ {\isacharcolon}{\kern0pt}{\isacharcolon}{\kern0pt}\ {\isachardoublequoteopen}BrakeSystem{\isachardoublequoteclose}\ \isakeywordTWO{and}\isanewline}%
\SNIP{lemma:cp-dotBrakeSystem----------------at-pre-3}{%
\ \ \ \ {\isasymtau}\ {\isacharcolon}{\kern0pt}{\isacharcolon}{\kern0pt}\ {\isachardoublequoteopen}{\isasymAA}\ st{\isachardoublequoteclose}\isanewline}%
\SNIP{lemma:cp-dotBrakeSystem----------------at-pre-4}{%
\ \ \isakeywordTWO{shows}\ {\isachardoublequoteopen}{\isacharparenleft}{\kern0pt}{\isacharparenleft}{\kern0pt}X{\isacharparenright}{\kern0pt}{\isachardot}{\kern0pt}brakeComponents{\isacharat}{\kern0pt}pre{\isacharparenright}{\kern0pt}\ {\isasymtau}\ {\isacharequal}{\kern0pt}\isanewline}%
\SNIP{lemma:cp-dotBrakeSystem----------------at-pre-5}{%
\ \ \ \ \ \ \ \ \ \ \ \ {\isacharparenleft}{\kern0pt}{\isacharparenleft}{\kern0pt}{\isasymlambda}\ {\isacharparenleft}{\kern0pt}{\isacharunderscore}{\kern0pt}{\isacharcolon}{\kern0pt}{\isacharcolon}{\kern0pt}{\isasymAA}\ st{\isacharparenright}{\kern0pt}{\isachardot}{\kern0pt}\ X\ {\isasymtau}{\isacharparenright}{\kern0pt}{\isachardot}{\kern0pt}brakeComponents{\isacharat}{\kern0pt}pre{\isacharparenright}{\kern0pt}\ {\isasymtau}{\isachardoublequoteclose}\isadelimproof
\endisadelimproof
\isanewline}%
\SNIP{lemma:cp-dotBrakeSystem----------------at-pre-6}{%
\isadelimproof
\ \ \endisadelimproof
\isatagproof
\isakeywordONE{by}\isamarkupfalse%
\ {\isacharparenleft}{\kern0pt}simp\ add{\isacharcolon}{\kern0pt}\ dot{\isacharunderscore}{\kern0pt}accessor{\isacharparenright}{\kern0pt}\endisatagproof
\isadelimproof
\endisadelimproof
}%
\SNIP{lemmas:cp-dotCAD-Model-----------I-0}{%
\setisabellecontext{Brake{\isacharunderscore}{\kern0pt}System}%
\isakeywordONE{lemmas}\isamarkupfalse%
\ cp{\isacharunderscore}{\kern0pt}dot\isactrlsub C\isactrlsub A\isactrlsub D\isactrlsub {\isacharunderscore}{\kern0pt}\isactrlsub M\isactrlsub o\isactrlsub d\isactrlsub e\isactrlsub l{\isasymN}{\isasymA}{\isasymM}{\isasymE}{\isasymS}{\isasymP}{\isasymA}{\isasymC}{\isasymE}{\isasymS}{\isacharunderscore}{\kern0pt}I\ {\isacharbrackleft}{\kern0pt}simp{\isacharcomma}{\kern0pt}\ intro{\isacharbang}{\kern0pt}{\isacharbrackright}{\kern0pt}{\isacharequal}{\kern0pt}\isanewline}%
\SNIP{lemmas:cp-dotCAD-Model-----------I-1}{%
\ \ cp{\isacharunderscore}{\kern0pt}dot\isactrlsub C\isactrlsub A\isactrlsub D\isactrlsub {\isacharunderscore}{\kern0pt}\isactrlsub M\isactrlsub o\isactrlsub d\isactrlsub e\isactrlsub l{\isasymN}{\isasymA}{\isasymM}{\isasymE}{\isasymS}{\isasymP}{\isasymA}{\isasymC}{\isasymE}{\isasymS}{\isacharbrackleft}{\kern0pt}THEN\ allI\ {\isacharbrackleft}{\kern0pt}THEN\ allI{\isacharbrackright}{\kern0pt}{\isacharcomma}{\kern0pt}\isanewline}%
\SNIP{lemmas:cp-dotCAD-Model-----------I-2}{%
\ \ \ \ \ \ \ \ \ \ \ \ of\ {\isachardoublequoteopen}{\isasymlambda}\ {\isacharparenleft}{\kern0pt}X{\isacharcolon}{\kern0pt}{\isacharcolon}{\kern0pt}CAD{\isacharunderscore}{\kern0pt}Model{\isacharparenright}{\kern0pt}\ {\isacharparenleft}{\kern0pt}{\isacharunderscore}{\kern0pt}{\isacharcolon}{\kern0pt}{\isacharcolon}{\kern0pt}{\isasymAA}\ st{\isacharparenright}{\kern0pt}{\isachardot}{\kern0pt}\ X{\isachardoublequoteclose}\isanewline}%
\SNIP{lemmas:cp-dotCAD-Model-----------I-3}{%
\ \ \ \ \ \ \ \ \ \ \ \ \ \ \ \ {\isachardoublequoteopen}{\isasymlambda}\ {\isacharparenleft}{\kern0pt}{\isacharunderscore}{\kern0pt}{\isacharcolon}{\kern0pt}{\isacharcolon}{\kern0pt}CAD{\isacharunderscore}{\kern0pt}Model{\isacharparenright}{\kern0pt}\ {\isacharparenleft}{\kern0pt}{\isasymtau}{\isacharcolon}{\kern0pt}{\isacharcolon}{\kern0pt}{\isasymAA}\ st{\isacharparenright}{\kern0pt}{\isachardot}{\kern0pt}\ {\isasymtau}{\isachardoublequoteclose}{\isacharcomma}{\kern0pt}\ THEN\ cpI{\isadigit{1}}{\isacharbrackright}{\kern0pt}}%
\SNIP{lemmas:cp-dotCAD-Model-----------at-pre-I-0}{%
\setisabellecontext{Brake{\isacharunderscore}{\kern0pt}System}%
\isakeywordONE{lemmas}\isamarkupfalse%
\ cp{\isacharunderscore}{\kern0pt}dot\isactrlsub C\isactrlsub A\isactrlsub D\isactrlsub {\isacharunderscore}{\kern0pt}\isactrlsub M\isactrlsub o\isactrlsub d\isactrlsub e\isactrlsub l{\isasymN}{\isasymA}{\isasymM}{\isasymE}{\isasymS}{\isasymP}{\isasymA}{\isasymC}{\isasymE}{\isasymS}{\isacharunderscore}{\kern0pt}at{\isacharunderscore}{\kern0pt}pre{\isacharunderscore}{\kern0pt}I\ {\isacharbrackleft}{\kern0pt}simp{\isacharcomma}{\kern0pt}\ intro{\isacharbang}{\kern0pt}{\isacharbrackright}{\kern0pt}{\isacharequal}{\kern0pt}\isanewline}%
\SNIP{lemmas:cp-dotCAD-Model-----------at-pre-I-1}{%
\ \ cp{\isacharunderscore}{\kern0pt}dot\isactrlsub C\isactrlsub A\isactrlsub D\isactrlsub {\isacharunderscore}{\kern0pt}\isactrlsub M\isactrlsub o\isactrlsub d\isactrlsub e\isactrlsub l{\isasymN}{\isasymA}{\isasymM}{\isasymE}{\isasymS}{\isasymP}{\isasymA}{\isasymC}{\isasymE}{\isasymS}{\isacharunderscore}{\kern0pt}at{\isacharunderscore}{\kern0pt}pre{\isacharbrackleft}{\kern0pt}THEN\ allI\ {\isacharbrackleft}{\kern0pt}THEN\ allI{\isacharbrackright}{\kern0pt}{\isacharcomma}{\kern0pt}\isanewline}%
\SNIP{lemmas:cp-dotCAD-Model-----------at-pre-I-2}{%
\ \ \ \ \ \ \ \ \ \ \ \ of\ {\isachardoublequoteopen}{\isasymlambda}\ {\isacharparenleft}{\kern0pt}X{\isacharcolon}{\kern0pt}{\isacharcolon}{\kern0pt}CAD{\isacharunderscore}{\kern0pt}Model{\isacharparenright}{\kern0pt}\ {\isacharparenleft}{\kern0pt}{\isacharunderscore}{\kern0pt}{\isacharcolon}{\kern0pt}{\isacharcolon}{\kern0pt}{\isasymAA}\ st{\isacharparenright}{\kern0pt}{\isachardot}{\kern0pt}\ X{\isachardoublequoteclose}\isanewline}%
\SNIP{lemmas:cp-dotCAD-Model-----------at-pre-I-3}{%
\ \ \ \ \ \ \ \ \ \ \ \ \ \ \ \ {\isachardoublequoteopen}{\isasymlambda}\ {\isacharparenleft}{\kern0pt}{\isacharunderscore}{\kern0pt}{\isacharcolon}{\kern0pt}{\isacharcolon}{\kern0pt}CAD{\isacharunderscore}{\kern0pt}Model{\isacharparenright}{\kern0pt}\ {\isacharparenleft}{\kern0pt}{\isasymtau}{\isacharcolon}{\kern0pt}{\isacharcolon}{\kern0pt}{\isasymAA}\ st{\isacharparenright}{\kern0pt}{\isachardot}{\kern0pt}\ {\isasymtau}{\isachardoublequoteclose}{\isacharcomma}{\kern0pt}\ THEN\ cpI{\isadigit{1}}{\isacharbrackright}{\kern0pt}}%
\SNIP{lemmas:cp-dotBrakeSystem----------------I-0}{%
\setisabellecontext{Brake{\isacharunderscore}{\kern0pt}System}%
\isakeywordONE{lemmas}\isamarkupfalse%
\ cp{\isacharunderscore}{\kern0pt}dot\isactrlsub B\isactrlsub r\isactrlsub a\isactrlsub k\isactrlsub e\isactrlsub S\isactrlsub y\isactrlsub s\isactrlsub t\isactrlsub e\isactrlsub m{\isasymB}{\isasymR}{\isasymA}{\isasymK}{\isasymE}{\isasymC}{\isasymO}{\isasymM}{\isasymP}{\isasymO}{\isasymN}{\isasymE}{\isasymN}{\isasymT}{\isasymS}{\isacharunderscore}{\kern0pt}I\ {\isacharbrackleft}{\kern0pt}simp{\isacharcomma}{\kern0pt}\ intro{\isacharbang}{\kern0pt}{\isacharbrackright}{\kern0pt}{\isacharequal}{\kern0pt}\isanewline}%
\SNIP{lemmas:cp-dotBrakeSystem----------------I-1}{%
\ \ cp{\isacharunderscore}{\kern0pt}dot\isactrlsub B\isactrlsub r\isactrlsub a\isactrlsub k\isactrlsub e\isactrlsub S\isactrlsub y\isactrlsub s\isactrlsub t\isactrlsub e\isactrlsub m{\isasymB}{\isasymR}{\isasymA}{\isasymK}{\isasymE}{\isasymC}{\isasymO}{\isasymM}{\isasymP}{\isasymO}{\isasymN}{\isasymE}{\isasymN}{\isasymT}{\isasymS}{\isacharbrackleft}{\kern0pt}THEN\ allI\ {\isacharbrackleft}{\kern0pt}THEN\ allI{\isacharbrackright}{\kern0pt}{\isacharcomma}{\kern0pt}\isanewline}%
\SNIP{lemmas:cp-dotBrakeSystem----------------I-2}{%
\ \ \ \ \ \ \ \ \ \ \ \ of\ {\isachardoublequoteopen}{\isasymlambda}\ {\isacharparenleft}{\kern0pt}X{\isacharcolon}{\kern0pt}{\isacharcolon}{\kern0pt}BrakeSystem{\isacharparenright}{\kern0pt}\ {\isacharparenleft}{\kern0pt}{\isacharunderscore}{\kern0pt}{\isacharcolon}{\kern0pt}{\isacharcolon}{\kern0pt}{\isasymAA}\ st{\isacharparenright}{\kern0pt}{\isachardot}{\kern0pt}\ X{\isachardoublequoteclose}\isanewline}%
\SNIP{lemmas:cp-dotBrakeSystem----------------I-3}{%
\ \ \ \ \ \ \ \ \ \ \ \ \ \ \ \ {\isachardoublequoteopen}{\isasymlambda}\ {\isacharparenleft}{\kern0pt}{\isacharunderscore}{\kern0pt}{\isacharcolon}{\kern0pt}{\isacharcolon}{\kern0pt}BrakeSystem{\isacharparenright}{\kern0pt}\ {\isacharparenleft}{\kern0pt}{\isasymtau}{\isacharcolon}{\kern0pt}{\isacharcolon}{\kern0pt}{\isasymAA}\ st{\isacharparenright}{\kern0pt}{\isachardot}{\kern0pt}\ {\isasymtau}{\isachardoublequoteclose}{\isacharcomma}{\kern0pt}\ THEN\ cpI{\isadigit{1}}{\isacharbrackright}{\kern0pt}}%
\SNIP{lemmas:cp-dotBrakeSystem----------------at-pre-I-0}{%
\setisabellecontext{Brake{\isacharunderscore}{\kern0pt}System}%
\isakeywordONE{lemmas}\isamarkupfalse%
\ cp{\isacharunderscore}{\kern0pt}dot\isactrlsub B\isactrlsub r\isactrlsub a\isactrlsub k\isactrlsub e\isactrlsub S\isactrlsub y\isactrlsub s\isactrlsub t\isactrlsub e\isactrlsub m{\isasymB}{\isasymR}{\isasymA}{\isasymK}{\isasymE}{\isasymC}{\isasymO}{\isasymM}{\isasymP}{\isasymO}{\isasymN}{\isasymE}{\isasymN}{\isasymT}{\isasymS}{\isacharunderscore}{\kern0pt}at{\isacharunderscore}{\kern0pt}pre{\isacharunderscore}{\kern0pt}I\ {\isacharbrackleft}{\kern0pt}simp{\isacharcomma}{\kern0pt}\ intro{\isacharbang}{\kern0pt}{\isacharbrackright}{\kern0pt}{\isacharequal}{\kern0pt}\isanewline}%
\SNIP{lemmas:cp-dotBrakeSystem----------------at-pre-I-1}{%
\ \ cp{\isacharunderscore}{\kern0pt}dot\isactrlsub B\isactrlsub r\isactrlsub a\isactrlsub k\isactrlsub e\isactrlsub S\isactrlsub y\isactrlsub s\isactrlsub t\isactrlsub e\isactrlsub m{\isasymB}{\isasymR}{\isasymA}{\isasymK}{\isasymE}{\isasymC}{\isasymO}{\isasymM}{\isasymP}{\isasymO}{\isasymN}{\isasymE}{\isasymN}{\isasymT}{\isasymS}{\isacharunderscore}{\kern0pt}at{\isacharunderscore}{\kern0pt}pre{\isacharbrackleft}{\kern0pt}THEN\ allI\ {\isacharbrackleft}{\kern0pt}THEN\ allI{\isacharbrackright}{\kern0pt}{\isacharcomma}{\kern0pt}\isanewline}%
\SNIP{lemmas:cp-dotBrakeSystem----------------at-pre-I-2}{%
\ \ \ \ \ \ \ \ \ \ \ \ of\ {\isachardoublequoteopen}{\isasymlambda}\ {\isacharparenleft}{\kern0pt}X{\isacharcolon}{\kern0pt}{\isacharcolon}{\kern0pt}BrakeSystem{\isacharparenright}{\kern0pt}\ {\isacharparenleft}{\kern0pt}{\isacharunderscore}{\kern0pt}{\isacharcolon}{\kern0pt}{\isacharcolon}{\kern0pt}{\isasymAA}\ st{\isacharparenright}{\kern0pt}{\isachardot}{\kern0pt}\ X{\isachardoublequoteclose}\isanewline}%
\SNIP{lemmas:cp-dotBrakeSystem----------------at-pre-I-3}{%
\ \ \ \ \ \ \ \ \ \ \ \ \ \ \ \ {\isachardoublequoteopen}{\isasymlambda}\ {\isacharparenleft}{\kern0pt}{\isacharunderscore}{\kern0pt}{\isacharcolon}{\kern0pt}{\isacharcolon}{\kern0pt}BrakeSystem{\isacharparenright}{\kern0pt}\ {\isacharparenleft}{\kern0pt}{\isasymtau}{\isacharcolon}{\kern0pt}{\isacharcolon}{\kern0pt}{\isasymAA}\ st{\isacharparenright}{\kern0pt}{\isachardot}{\kern0pt}\ {\isasymtau}{\isachardoublequoteclose}{\isacharcomma}{\kern0pt}\ THEN\ cpI{\isadigit{1}}{\isacharbrackright}{\kern0pt}}%
\SNIP{lemma:dotBrakeCaliper----------nullstrict-0}{%
\setisabellecontext{Brake{\isacharunderscore}{\kern0pt}System}%
\isakeywordONE{lemma}\isamarkupfalse%
\ dot\isactrlsub B\isactrlsub r\isactrlsub a\isactrlsub k\isactrlsub e\isactrlsub C\isactrlsub a\isactrlsub l\isactrlsub i\isactrlsub p\isactrlsub e\isactrlsub r{\isasymB}{\isasymR}{\isasymA}{\isasymK}{\isasymE}{\isasymP}{\isasymA}{\isasymD}{\isasymS}{\isacharunderscore}{\kern0pt}nullstrict\ {\isacharbrackleft}{\kern0pt}simp{\isacharbrackright}{\kern0pt}{\isacharcolon}{\kern0pt}\isanewline}%
\SNIP{lemma:dotBrakeCaliper----------nullstrict-1}{%
\ \ {\isachardoublequoteopen}{\isacharparenleft}{\kern0pt}null{\isacharcolon}{\kern0pt}{\isacharcolon}{\kern0pt}BrakeCaliper{\isacharparenright}{\kern0pt}{\isachardot}{\kern0pt}brakePads\ {\isacharequal}{\kern0pt}\ invalid{\isachardoublequoteclose}\isadelimproof
\endisadelimproof
\isanewline}%
\SNIP{lemma:dotBrakeCaliper----------nullstrict-2}{%
\isadelimproof
\ \ \endisadelimproof
\isatagproof
\isakeywordONE{unfolding}\isamarkupfalse%
\ dot{\isacharunderscore}{\kern0pt}accessor\ null{\isacharunderscore}{\kern0pt}fun{\isacharunderscore}{\kern0pt}def\ null{\isacharunderscore}{\kern0pt}option{\isacharunderscore}{\kern0pt}def\ bot{\isacharunderscore}{\kern0pt}option{\isacharunderscore}{\kern0pt}def%
\endisatagproof
\isanewline}%
\SNIP{lemma:dotBrakeCaliper----------nullstrict-3}{%
\isatagproof
\ \ \isakeywordONE{by}\isamarkupfalse%
\ {\isacharparenleft}{\kern0pt}rule\ ext{\isacharcomma}{\kern0pt}\ simp{\isacharparenright}{\kern0pt}\endisatagproof
\isadelimproof
\endisadelimproof
}%
\SNIP{lemma:dotBrakeCaliper----------at-pre-nullstrict-0}{%
\setisabellecontext{Brake{\isacharunderscore}{\kern0pt}System}%
\isakeywordONE{lemma}\isamarkupfalse%
\ dot\isactrlsub B\isactrlsub r\isactrlsub a\isactrlsub k\isactrlsub e\isactrlsub C\isactrlsub a\isactrlsub l\isactrlsub i\isactrlsub p\isactrlsub e\isactrlsub r{\isasymB}{\isasymR}{\isasymA}{\isasymK}{\isasymE}{\isasymP}{\isasymA}{\isasymD}{\isasymS}{\isacharunderscore}{\kern0pt}at{\isacharunderscore}{\kern0pt}pre{\isacharunderscore}{\kern0pt}nullstrict\ {\isacharbrackleft}{\kern0pt}simp{\isacharbrackright}{\kern0pt}{\isacharcolon}{\kern0pt}\isanewline}%
\SNIP{lemma:dotBrakeCaliper----------at-pre-nullstrict-1}{%
\ \ {\isachardoublequoteopen}{\isacharparenleft}{\kern0pt}null{\isacharcolon}{\kern0pt}{\isacharcolon}{\kern0pt}BrakeCaliper{\isacharparenright}{\kern0pt}{\isachardot}{\kern0pt}brakePads{\isacharat}{\kern0pt}pre\ {\isacharequal}{\kern0pt}\ invalid{\isachardoublequoteclose}\isadelimproof
\endisadelimproof
\isanewline}%
\SNIP{lemma:dotBrakeCaliper----------at-pre-nullstrict-2}{%
\isadelimproof
\ \ \endisadelimproof
\isatagproof
\isakeywordONE{unfolding}\isamarkupfalse%
\ dot{\isacharunderscore}{\kern0pt}accessor\ null{\isacharunderscore}{\kern0pt}fun{\isacharunderscore}{\kern0pt}def\ null{\isacharunderscore}{\kern0pt}option{\isacharunderscore}{\kern0pt}def\ bot{\isacharunderscore}{\kern0pt}option{\isacharunderscore}{\kern0pt}def%
\endisatagproof
\isanewline}%
\SNIP{lemma:dotBrakeCaliper----------at-pre-nullstrict-3}{%
\isatagproof
\ \ \isakeywordONE{by}\isamarkupfalse%
\ {\isacharparenleft}{\kern0pt}rule\ ext{\isacharcomma}{\kern0pt}\ simp{\isacharparenright}{\kern0pt}\endisatagproof
\isadelimproof
\endisadelimproof
}%
\SNIP{lemma:dotBrakeCaliper----------strict-0}{%
\setisabellecontext{Brake{\isacharunderscore}{\kern0pt}System}%
\isakeywordONE{lemma}\isamarkupfalse%
\ dot\isactrlsub B\isactrlsub r\isactrlsub a\isactrlsub k\isactrlsub e\isactrlsub C\isactrlsub a\isactrlsub l\isactrlsub i\isactrlsub p\isactrlsub e\isactrlsub r{\isasymB}{\isasymR}{\isasymA}{\isasymK}{\isasymE}{\isasymP}{\isasymA}{\isasymD}{\isasymS}{\isacharunderscore}{\kern0pt}strict\ {\isacharbrackleft}{\kern0pt}simp{\isacharbrackright}{\kern0pt}{\isacharcolon}{\kern0pt}\isanewline}%
\SNIP{lemma:dotBrakeCaliper----------strict-1}{%
\ \ {\isachardoublequoteopen}{\isacharparenleft}{\kern0pt}invalid{\isacharcolon}{\kern0pt}{\isacharcolon}{\kern0pt}BrakeCaliper{\isacharparenright}{\kern0pt}{\isachardot}{\kern0pt}brakePads\ {\isacharequal}{\kern0pt}\ invalid{\isachardoublequoteclose}\isadelimproof
\endisadelimproof
\isanewline}%
\SNIP{lemma:dotBrakeCaliper----------strict-2}{%
\isadelimproof
\ \ \endisadelimproof
\isatagproof
\isakeywordONE{by}\isamarkupfalse%
\ {\isacharparenleft}{\kern0pt}rule\ ext{\isacharcomma}{\kern0pt}\ simp\ add{\isacharcolon}{\kern0pt}\ dot{\isacharunderscore}{\kern0pt}accessor\ bot{\isacharunderscore}{\kern0pt}option{\isacharunderscore}{\kern0pt}def\ invalid{\isacharunderscore}{\kern0pt}def{\isacharparenright}{\kern0pt}\endisatagproof
\isadelimproof
\endisadelimproof
}%
\SNIP{lemma:dotBrakeCaliper----------at-pre-strict-0}{%
\setisabellecontext{Brake{\isacharunderscore}{\kern0pt}System}%
\isakeywordONE{lemma}\isamarkupfalse%
\ dot\isactrlsub B\isactrlsub r\isactrlsub a\isactrlsub k\isactrlsub e\isactrlsub C\isactrlsub a\isactrlsub l\isactrlsub i\isactrlsub p\isactrlsub e\isactrlsub r{\isasymB}{\isasymR}{\isasymA}{\isasymK}{\isasymE}{\isasymP}{\isasymA}{\isasymD}{\isasymS}{\isacharunderscore}{\kern0pt}at{\isacharunderscore}{\kern0pt}pre{\isacharunderscore}{\kern0pt}strict\ {\isacharbrackleft}{\kern0pt}simp{\isacharbrackright}{\kern0pt}{\isacharcolon}{\kern0pt}\isanewline}%
\SNIP{lemma:dotBrakeCaliper----------at-pre-strict-1}{%
\ \ {\isachardoublequoteopen}{\isacharparenleft}{\kern0pt}invalid{\isacharcolon}{\kern0pt}{\isacharcolon}{\kern0pt}BrakeCaliper{\isacharparenright}{\kern0pt}{\isachardot}{\kern0pt}brakePads{\isacharat}{\kern0pt}pre\ {\isacharequal}{\kern0pt}\ invalid{\isachardoublequoteclose}\isadelimproof
\endisadelimproof
\isanewline}%
\SNIP{lemma:dotBrakeCaliper----------at-pre-strict-2}{%
\isadelimproof
\ \ \endisadelimproof
\isatagproof
\isakeywordONE{by}\isamarkupfalse%
\ {\isacharparenleft}{\kern0pt}rule\ ext{\isacharcomma}{\kern0pt}\ simp\ add{\isacharcolon}{\kern0pt}\ dot{\isacharunderscore}{\kern0pt}accessor\ bot{\isacharunderscore}{\kern0pt}option{\isacharunderscore}{\kern0pt}def\ invalid{\isacharunderscore}{\kern0pt}def{\isacharparenright}{\kern0pt}\endisatagproof
\isadelimproof
\endisadelimproof
}%
\SNIP{lemma:dotNamespace-----------nullstrict-0}{%
\setisabellecontext{Brake{\isacharunderscore}{\kern0pt}System}%
\isakeywordONE{lemma}\isamarkupfalse%
\ dot\isactrlsub N\isactrlsub a\isactrlsub m\isactrlsub e\isactrlsub s\isactrlsub p\isactrlsub a\isactrlsub c\isactrlsub e{\isasymP}{\isasymA}{\isasymR}{\isasymA}{\isasymM}{\isasymE}{\isasymT}{\isasymE}{\isasymR}{\isasymS}{\isacharunderscore}{\kern0pt}nullstrict\ {\isacharbrackleft}{\kern0pt}simp{\isacharbrackright}{\kern0pt}{\isacharcolon}{\kern0pt}\isanewline}%
\SNIP{lemma:dotNamespace-----------nullstrict-1}{%
\ \ {\isachardoublequoteopen}{\isacharparenleft}{\kern0pt}null{\isacharcolon}{\kern0pt}{\isacharcolon}{\kern0pt}Namespace{\isacharparenright}{\kern0pt}{\isachardot}{\kern0pt}parameters\ {\isacharequal}{\kern0pt}\ invalid{\isachardoublequoteclose}\isadelimproof
\endisadelimproof
\isanewline}%
\SNIP{lemma:dotNamespace-----------nullstrict-2}{%
\isadelimproof
\ \ \endisadelimproof
\isatagproof
\isakeywordONE{unfolding}\isamarkupfalse%
\ dot{\isacharunderscore}{\kern0pt}accessor\ null{\isacharunderscore}{\kern0pt}fun{\isacharunderscore}{\kern0pt}def\ null{\isacharunderscore}{\kern0pt}option{\isacharunderscore}{\kern0pt}def\ bot{\isacharunderscore}{\kern0pt}option{\isacharunderscore}{\kern0pt}def%
\endisatagproof
\isanewline}%
\SNIP{lemma:dotNamespace-----------nullstrict-3}{%
\isatagproof
\ \ \isakeywordONE{by}\isamarkupfalse%
\ {\isacharparenleft}{\kern0pt}rule\ ext{\isacharcomma}{\kern0pt}\ simp{\isacharparenright}{\kern0pt}\endisatagproof
\isadelimproof
\endisadelimproof
}%
\SNIP{lemma:dotNamespace-----------at-pre-nullstrict-0}{%
\setisabellecontext{Brake{\isacharunderscore}{\kern0pt}System}%
\isakeywordONE{lemma}\isamarkupfalse%
\ dot\isactrlsub N\isactrlsub a\isactrlsub m\isactrlsub e\isactrlsub s\isactrlsub p\isactrlsub a\isactrlsub c\isactrlsub e{\isasymP}{\isasymA}{\isasymR}{\isasymA}{\isasymM}{\isasymE}{\isasymT}{\isasymE}{\isasymR}{\isasymS}{\isacharunderscore}{\kern0pt}at{\isacharunderscore}{\kern0pt}pre{\isacharunderscore}{\kern0pt}nullstrict\ {\isacharbrackleft}{\kern0pt}simp{\isacharbrackright}{\kern0pt}{\isacharcolon}{\kern0pt}\isanewline}%
\SNIP{lemma:dotNamespace-----------at-pre-nullstrict-1}{%
\ \ {\isachardoublequoteopen}{\isacharparenleft}{\kern0pt}null{\isacharcolon}{\kern0pt}{\isacharcolon}{\kern0pt}Namespace{\isacharparenright}{\kern0pt}{\isachardot}{\kern0pt}parameters{\isacharat}{\kern0pt}pre\ {\isacharequal}{\kern0pt}\ invalid{\isachardoublequoteclose}\isadelimproof
\endisadelimproof
\isanewline}%
\SNIP{lemma:dotNamespace-----------at-pre-nullstrict-2}{%
\isadelimproof
\ \ \endisadelimproof
\isatagproof
\isakeywordONE{unfolding}\isamarkupfalse%
\ dot{\isacharunderscore}{\kern0pt}accessor\ null{\isacharunderscore}{\kern0pt}fun{\isacharunderscore}{\kern0pt}def\ null{\isacharunderscore}{\kern0pt}option{\isacharunderscore}{\kern0pt}def\ bot{\isacharunderscore}{\kern0pt}option{\isacharunderscore}{\kern0pt}def%
\endisatagproof
\isanewline}%
\SNIP{lemma:dotNamespace-----------at-pre-nullstrict-3}{%
\isatagproof
\ \ \isakeywordONE{by}\isamarkupfalse%
\ {\isacharparenleft}{\kern0pt}rule\ ext{\isacharcomma}{\kern0pt}\ simp{\isacharparenright}{\kern0pt}\endisatagproof
\isadelimproof
\endisadelimproof
}%
\SNIP{lemma:dotNamespace-----------strict-0}{%
\setisabellecontext{Brake{\isacharunderscore}{\kern0pt}System}%
\isakeywordONE{lemma}\isamarkupfalse%
\ dot\isactrlsub N\isactrlsub a\isactrlsub m\isactrlsub e\isactrlsub s\isactrlsub p\isactrlsub a\isactrlsub c\isactrlsub e{\isasymP}{\isasymA}{\isasymR}{\isasymA}{\isasymM}{\isasymE}{\isasymT}{\isasymE}{\isasymR}{\isasymS}{\isacharunderscore}{\kern0pt}strict\ {\isacharbrackleft}{\kern0pt}simp{\isacharbrackright}{\kern0pt}{\isacharcolon}{\kern0pt}\isanewline}%
\SNIP{lemma:dotNamespace-----------strict-1}{%
\ \ {\isachardoublequoteopen}{\isacharparenleft}{\kern0pt}invalid{\isacharcolon}{\kern0pt}{\isacharcolon}{\kern0pt}Namespace{\isacharparenright}{\kern0pt}{\isachardot}{\kern0pt}parameters\ {\isacharequal}{\kern0pt}\ invalid{\isachardoublequoteclose}\isadelimproof
\endisadelimproof
\isanewline}%
\SNIP{lemma:dotNamespace-----------strict-2}{%
\isadelimproof
\ \ \endisadelimproof
\isatagproof
\isakeywordONE{by}\isamarkupfalse%
\ {\isacharparenleft}{\kern0pt}rule\ ext{\isacharcomma}{\kern0pt}\ simp\ add{\isacharcolon}{\kern0pt}\ dot{\isacharunderscore}{\kern0pt}accessor\ bot{\isacharunderscore}{\kern0pt}option{\isacharunderscore}{\kern0pt}def\ invalid{\isacharunderscore}{\kern0pt}def{\isacharparenright}{\kern0pt}\endisatagproof
\isadelimproof
\endisadelimproof
}%
\SNIP{lemma:dotNamespace-----------at-pre-strict-0}{%
\setisabellecontext{Brake{\isacharunderscore}{\kern0pt}System}%
\isakeywordONE{lemma}\isamarkupfalse%
\ dot\isactrlsub N\isactrlsub a\isactrlsub m\isactrlsub e\isactrlsub s\isactrlsub p\isactrlsub a\isactrlsub c\isactrlsub e{\isasymP}{\isasymA}{\isasymR}{\isasymA}{\isasymM}{\isasymE}{\isasymT}{\isasymE}{\isasymR}{\isasymS}{\isacharunderscore}{\kern0pt}at{\isacharunderscore}{\kern0pt}pre{\isacharunderscore}{\kern0pt}strict\ {\isacharbrackleft}{\kern0pt}simp{\isacharbrackright}{\kern0pt}{\isacharcolon}{\kern0pt}\isanewline}%
\SNIP{lemma:dotNamespace-----------at-pre-strict-1}{%
\ \ {\isachardoublequoteopen}{\isacharparenleft}{\kern0pt}invalid{\isacharcolon}{\kern0pt}{\isacharcolon}{\kern0pt}Namespace{\isacharparenright}{\kern0pt}{\isachardot}{\kern0pt}parameters{\isacharat}{\kern0pt}pre\ {\isacharequal}{\kern0pt}\ invalid{\isachardoublequoteclose}\isadelimproof
\endisadelimproof
\isanewline}%
\SNIP{lemma:dotNamespace-----------at-pre-strict-2}{%
\isadelimproof
\ \ \endisadelimproof
\isatagproof
\isakeywordONE{by}\isamarkupfalse%
\ {\isacharparenleft}{\kern0pt}rule\ ext{\isacharcomma}{\kern0pt}\ simp\ add{\isacharcolon}{\kern0pt}\ dot{\isacharunderscore}{\kern0pt}accessor\ bot{\isacharunderscore}{\kern0pt}option{\isacharunderscore}{\kern0pt}def\ invalid{\isacharunderscore}{\kern0pt}def{\isacharparenright}{\kern0pt}\endisatagproof
\isadelimproof
\endisadelimproof
}%
\SNIP{lemma:dotCAD-Model-----------nullstrict-0}{%
\setisabellecontext{Brake{\isacharunderscore}{\kern0pt}System}%
\isakeywordONE{lemma}\isamarkupfalse%
\ dot\isactrlsub C\isactrlsub A\isactrlsub D\isactrlsub {\isacharunderscore}{\kern0pt}\isactrlsub M\isactrlsub o\isactrlsub d\isactrlsub e\isactrlsub l{\isasymN}{\isasymA}{\isasymM}{\isasymE}{\isasymS}{\isasymP}{\isasymA}{\isasymC}{\isasymE}{\isasymS}{\isacharunderscore}{\kern0pt}nullstrict\ {\isacharbrackleft}{\kern0pt}simp{\isacharbrackright}{\kern0pt}{\isacharcolon}{\kern0pt}\isanewline}%
\SNIP{lemma:dotCAD-Model-----------nullstrict-1}{%
\ \ {\isachardoublequoteopen}{\isacharparenleft}{\kern0pt}null{\isacharcolon}{\kern0pt}{\isacharcolon}{\kern0pt}CAD{\isacharunderscore}{\kern0pt}Model{\isacharparenright}{\kern0pt}{\isachardot}{\kern0pt}namespaces\ {\isacharequal}{\kern0pt}\ invalid{\isachardoublequoteclose}\isadelimproof
\endisadelimproof
\isanewline}%
\SNIP{lemma:dotCAD-Model-----------nullstrict-2}{%
\isadelimproof
\ \ \endisadelimproof
\isatagproof
\isakeywordONE{unfolding}\isamarkupfalse%
\ dot{\isacharunderscore}{\kern0pt}accessor\ null{\isacharunderscore}{\kern0pt}fun{\isacharunderscore}{\kern0pt}def\ null{\isacharunderscore}{\kern0pt}option{\isacharunderscore}{\kern0pt}def\ bot{\isacharunderscore}{\kern0pt}option{\isacharunderscore}{\kern0pt}def%
\endisatagproof
\isanewline}%
\SNIP{lemma:dotCAD-Model-----------nullstrict-3}{%
\isatagproof
\ \ \isakeywordONE{by}\isamarkupfalse%
\ {\isacharparenleft}{\kern0pt}rule\ ext{\isacharcomma}{\kern0pt}\ simp{\isacharparenright}{\kern0pt}\endisatagproof
\isadelimproof
\endisadelimproof
}%
\SNIP{lemma:dotCAD-Model-----------at-pre-nullstrict-0}{%
\setisabellecontext{Brake{\isacharunderscore}{\kern0pt}System}%
\isakeywordONE{lemma}\isamarkupfalse%
\ dot\isactrlsub C\isactrlsub A\isactrlsub D\isactrlsub {\isacharunderscore}{\kern0pt}\isactrlsub M\isactrlsub o\isactrlsub d\isactrlsub e\isactrlsub l{\isasymN}{\isasymA}{\isasymM}{\isasymE}{\isasymS}{\isasymP}{\isasymA}{\isasymC}{\isasymE}{\isasymS}{\isacharunderscore}{\kern0pt}at{\isacharunderscore}{\kern0pt}pre{\isacharunderscore}{\kern0pt}nullstrict\ {\isacharbrackleft}{\kern0pt}simp{\isacharbrackright}{\kern0pt}{\isacharcolon}{\kern0pt}\isanewline}%
\SNIP{lemma:dotCAD-Model-----------at-pre-nullstrict-1}{%
\ \ {\isachardoublequoteopen}{\isacharparenleft}{\kern0pt}null{\isacharcolon}{\kern0pt}{\isacharcolon}{\kern0pt}CAD{\isacharunderscore}{\kern0pt}Model{\isacharparenright}{\kern0pt}{\isachardot}{\kern0pt}namespaces{\isacharat}{\kern0pt}pre\ {\isacharequal}{\kern0pt}\ invalid{\isachardoublequoteclose}\isadelimproof
\endisadelimproof
\isanewline}%
\SNIP{lemma:dotCAD-Model-----------at-pre-nullstrict-2}{%
\isadelimproof
\ \ \endisadelimproof
\isatagproof
\isakeywordONE{unfolding}\isamarkupfalse%
\ dot{\isacharunderscore}{\kern0pt}accessor\ null{\isacharunderscore}{\kern0pt}fun{\isacharunderscore}{\kern0pt}def\ null{\isacharunderscore}{\kern0pt}option{\isacharunderscore}{\kern0pt}def\ bot{\isacharunderscore}{\kern0pt}option{\isacharunderscore}{\kern0pt}def%
\endisatagproof
\isanewline}%
\SNIP{lemma:dotCAD-Model-----------at-pre-nullstrict-3}{%
\isatagproof
\ \ \isakeywordONE{by}\isamarkupfalse%
\ {\isacharparenleft}{\kern0pt}rule\ ext{\isacharcomma}{\kern0pt}\ simp{\isacharparenright}{\kern0pt}\endisatagproof
\isadelimproof
\endisadelimproof
}%
\SNIP{lemma:dotCAD-Model-----------strict-0}{%
\setisabellecontext{Brake{\isacharunderscore}{\kern0pt}System}%
\isakeywordONE{lemma}\isamarkupfalse%
\ dot\isactrlsub C\isactrlsub A\isactrlsub D\isactrlsub {\isacharunderscore}{\kern0pt}\isactrlsub M\isactrlsub o\isactrlsub d\isactrlsub e\isactrlsub l{\isasymN}{\isasymA}{\isasymM}{\isasymE}{\isasymS}{\isasymP}{\isasymA}{\isasymC}{\isasymE}{\isasymS}{\isacharunderscore}{\kern0pt}strict\ {\isacharbrackleft}{\kern0pt}simp{\isacharbrackright}{\kern0pt}{\isacharcolon}{\kern0pt}\isanewline}%
\SNIP{lemma:dotCAD-Model-----------strict-1}{%
\ \ {\isachardoublequoteopen}{\isacharparenleft}{\kern0pt}invalid{\isacharcolon}{\kern0pt}{\isacharcolon}{\kern0pt}CAD{\isacharunderscore}{\kern0pt}Model{\isacharparenright}{\kern0pt}{\isachardot}{\kern0pt}namespaces\ {\isacharequal}{\kern0pt}\ invalid{\isachardoublequoteclose}\isadelimproof
\endisadelimproof
\isanewline}%
\SNIP{lemma:dotCAD-Model-----------strict-2}{%
\isadelimproof
\ \ \endisadelimproof
\isatagproof
\isakeywordONE{by}\isamarkupfalse%
\ {\isacharparenleft}{\kern0pt}rule\ ext{\isacharcomma}{\kern0pt}\ simp\ add{\isacharcolon}{\kern0pt}\ dot{\isacharunderscore}{\kern0pt}accessor\ bot{\isacharunderscore}{\kern0pt}option{\isacharunderscore}{\kern0pt}def\ invalid{\isacharunderscore}{\kern0pt}def{\isacharparenright}{\kern0pt}\endisatagproof
\isadelimproof
\endisadelimproof
}%
\SNIP{lemma:dotCAD-Model-----------at-pre-strict-0}{%
\setisabellecontext{Brake{\isacharunderscore}{\kern0pt}System}%
\isakeywordONE{lemma}\isamarkupfalse%
\ dot\isactrlsub C\isactrlsub A\isactrlsub D\isactrlsub {\isacharunderscore}{\kern0pt}\isactrlsub M\isactrlsub o\isactrlsub d\isactrlsub e\isactrlsub l{\isasymN}{\isasymA}{\isasymM}{\isasymE}{\isasymS}{\isasymP}{\isasymA}{\isasymC}{\isasymE}{\isasymS}{\isacharunderscore}{\kern0pt}at{\isacharunderscore}{\kern0pt}pre{\isacharunderscore}{\kern0pt}strict\ {\isacharbrackleft}{\kern0pt}simp{\isacharbrackright}{\kern0pt}{\isacharcolon}{\kern0pt}\isanewline}%
\SNIP{lemma:dotCAD-Model-----------at-pre-strict-1}{%
\ \ {\isachardoublequoteopen}{\isacharparenleft}{\kern0pt}invalid{\isacharcolon}{\kern0pt}{\isacharcolon}{\kern0pt}CAD{\isacharunderscore}{\kern0pt}Model{\isacharparenright}{\kern0pt}{\isachardot}{\kern0pt}namespaces{\isacharat}{\kern0pt}pre\ {\isacharequal}{\kern0pt}\ invalid{\isachardoublequoteclose}\isadelimproof
\endisadelimproof
\isanewline}%
\SNIP{lemma:dotCAD-Model-----------at-pre-strict-2}{%
\isadelimproof
\ \ \endisadelimproof
\isatagproof
\isakeywordONE{by}\isamarkupfalse%
\ {\isacharparenleft}{\kern0pt}rule\ ext{\isacharcomma}{\kern0pt}\ simp\ add{\isacharcolon}{\kern0pt}\ dot{\isacharunderscore}{\kern0pt}accessor\ bot{\isacharunderscore}{\kern0pt}option{\isacharunderscore}{\kern0pt}def\ invalid{\isacharunderscore}{\kern0pt}def{\isacharparenright}{\kern0pt}\endisatagproof
\isadelimproof
\endisadelimproof
}%
\SNIP{lemma:dotBrakeSystem----------------nullstrict-0}{%
\setisabellecontext{Brake{\isacharunderscore}{\kern0pt}System}%
\isakeywordONE{lemma}\isamarkupfalse%
\ dot\isactrlsub B\isactrlsub r\isactrlsub a\isactrlsub k\isactrlsub e\isactrlsub S\isactrlsub y\isactrlsub s\isactrlsub t\isactrlsub e\isactrlsub m{\isasymB}{\isasymR}{\isasymA}{\isasymK}{\isasymE}{\isasymC}{\isasymO}{\isasymM}{\isasymP}{\isasymO}{\isasymN}{\isasymE}{\isasymN}{\isasymT}{\isasymS}{\isacharunderscore}{\kern0pt}nullstrict\ {\isacharbrackleft}{\kern0pt}simp{\isacharbrackright}{\kern0pt}{\isacharcolon}{\kern0pt}\isanewline}%
\SNIP{lemma:dotBrakeSystem----------------nullstrict-1}{%
\ \ {\isachardoublequoteopen}{\isacharparenleft}{\kern0pt}null{\isacharcolon}{\kern0pt}{\isacharcolon}{\kern0pt}BrakeSystem{\isacharparenright}{\kern0pt}{\isachardot}{\kern0pt}brakeComponents\ {\isacharequal}{\kern0pt}\ invalid{\isachardoublequoteclose}\isadelimproof
\endisadelimproof
\isanewline}%
\SNIP{lemma:dotBrakeSystem----------------nullstrict-2}{%
\isadelimproof
\ \ \endisadelimproof
\isatagproof
\isakeywordONE{unfolding}\isamarkupfalse%
\ dot{\isacharunderscore}{\kern0pt}accessor\ null{\isacharunderscore}{\kern0pt}fun{\isacharunderscore}{\kern0pt}def\ null{\isacharunderscore}{\kern0pt}option{\isacharunderscore}{\kern0pt}def\ bot{\isacharunderscore}{\kern0pt}option{\isacharunderscore}{\kern0pt}def%
\endisatagproof
\isanewline}%
\SNIP{lemma:dotBrakeSystem----------------nullstrict-3}{%
\isatagproof
\ \ \isakeywordONE{by}\isamarkupfalse%
\ {\isacharparenleft}{\kern0pt}rule\ ext{\isacharcomma}{\kern0pt}\ simp{\isacharparenright}{\kern0pt}\endisatagproof
\isadelimproof
\endisadelimproof
}%
\SNIP{lemma:dotBrakeSystem----------------at-pre-nullstrict-0}{%
\setisabellecontext{Brake{\isacharunderscore}{\kern0pt}System}%
\isakeywordONE{lemma}\isamarkupfalse%
\ dot\isactrlsub B\isactrlsub r\isactrlsub a\isactrlsub k\isactrlsub e\isactrlsub S\isactrlsub y\isactrlsub s\isactrlsub t\isactrlsub e\isactrlsub m{\isasymB}{\isasymR}{\isasymA}{\isasymK}{\isasymE}{\isasymC}{\isasymO}{\isasymM}{\isasymP}{\isasymO}{\isasymN}{\isasymE}{\isasymN}{\isasymT}{\isasymS}{\isacharunderscore}{\kern0pt}at{\isacharunderscore}{\kern0pt}pre{\isacharunderscore}{\kern0pt}nullstrict\ {\isacharbrackleft}{\kern0pt}simp{\isacharbrackright}{\kern0pt}{\isacharcolon}{\kern0pt}\isanewline}%
\SNIP{lemma:dotBrakeSystem----------------at-pre-nullstrict-1}{%
\ \ {\isachardoublequoteopen}{\isacharparenleft}{\kern0pt}null{\isacharcolon}{\kern0pt}{\isacharcolon}{\kern0pt}BrakeSystem{\isacharparenright}{\kern0pt}{\isachardot}{\kern0pt}brakeComponents{\isacharat}{\kern0pt}pre\ {\isacharequal}{\kern0pt}\ invalid{\isachardoublequoteclose}\isadelimproof
\endisadelimproof
\isanewline}%
\SNIP{lemma:dotBrakeSystem----------------at-pre-nullstrict-2}{%
\isadelimproof
\ \ \endisadelimproof
\isatagproof
\isakeywordONE{unfolding}\isamarkupfalse%
\ dot{\isacharunderscore}{\kern0pt}accessor\ null{\isacharunderscore}{\kern0pt}fun{\isacharunderscore}{\kern0pt}def\ null{\isacharunderscore}{\kern0pt}option{\isacharunderscore}{\kern0pt}def\ bot{\isacharunderscore}{\kern0pt}option{\isacharunderscore}{\kern0pt}def%
\endisatagproof
\isanewline}%
\SNIP{lemma:dotBrakeSystem----------------at-pre-nullstrict-3}{%
\isatagproof
\ \ \isakeywordONE{by}\isamarkupfalse%
\ {\isacharparenleft}{\kern0pt}rule\ ext{\isacharcomma}{\kern0pt}\ simp{\isacharparenright}{\kern0pt}\endisatagproof
\isadelimproof
\endisadelimproof
}%
\SNIP{lemma:dotBrakeSystem----------------strict-0}{%
\setisabellecontext{Brake{\isacharunderscore}{\kern0pt}System}%
\isakeywordONE{lemma}\isamarkupfalse%
\ dot\isactrlsub B\isactrlsub r\isactrlsub a\isactrlsub k\isactrlsub e\isactrlsub S\isactrlsub y\isactrlsub s\isactrlsub t\isactrlsub e\isactrlsub m{\isasymB}{\isasymR}{\isasymA}{\isasymK}{\isasymE}{\isasymC}{\isasymO}{\isasymM}{\isasymP}{\isasymO}{\isasymN}{\isasymE}{\isasymN}{\isasymT}{\isasymS}{\isacharunderscore}{\kern0pt}strict\ {\isacharbrackleft}{\kern0pt}simp{\isacharbrackright}{\kern0pt}{\isacharcolon}{\kern0pt}\isanewline}%
\SNIP{lemma:dotBrakeSystem----------------strict-1}{%
\ \ {\isachardoublequoteopen}{\isacharparenleft}{\kern0pt}invalid{\isacharcolon}{\kern0pt}{\isacharcolon}{\kern0pt}BrakeSystem{\isacharparenright}{\kern0pt}{\isachardot}{\kern0pt}brakeComponents\ {\isacharequal}{\kern0pt}\ invalid{\isachardoublequoteclose}\isadelimproof
\endisadelimproof
\isanewline}%
\SNIP{lemma:dotBrakeSystem----------------strict-2}{%
\isadelimproof
\ \ \endisadelimproof
\isatagproof
\isakeywordONE{by}\isamarkupfalse%
\ {\isacharparenleft}{\kern0pt}rule\ ext{\isacharcomma}{\kern0pt}\ simp\ add{\isacharcolon}{\kern0pt}\ dot{\isacharunderscore}{\kern0pt}accessor\ bot{\isacharunderscore}{\kern0pt}option{\isacharunderscore}{\kern0pt}def\ invalid{\isacharunderscore}{\kern0pt}def{\isacharparenright}{\kern0pt}\endisatagproof
\isadelimproof
\endisadelimproof
}%
\SNIP{lemma:dotBrakeSystem----------------at-pre-strict-0}{%
\setisabellecontext{Brake{\isacharunderscore}{\kern0pt}System}%
\isakeywordONE{lemma}\isamarkupfalse%
\ dot\isactrlsub B\isactrlsub r\isactrlsub a\isactrlsub k\isactrlsub e\isactrlsub S\isactrlsub y\isactrlsub s\isactrlsub t\isactrlsub e\isactrlsub m{\isasymB}{\isasymR}{\isasymA}{\isasymK}{\isasymE}{\isasymC}{\isasymO}{\isasymM}{\isasymP}{\isasymO}{\isasymN}{\isasymE}{\isasymN}{\isasymT}{\isasymS}{\isacharunderscore}{\kern0pt}at{\isacharunderscore}{\kern0pt}pre{\isacharunderscore}{\kern0pt}strict\ {\isacharbrackleft}{\kern0pt}simp{\isacharbrackright}{\kern0pt}{\isacharcolon}{\kern0pt}\isanewline}%
\SNIP{lemma:dotBrakeSystem----------------at-pre-strict-1}{%
\ \ {\isachardoublequoteopen}{\isacharparenleft}{\kern0pt}invalid{\isacharcolon}{\kern0pt}{\isacharcolon}{\kern0pt}BrakeSystem{\isacharparenright}{\kern0pt}{\isachardot}{\kern0pt}brakeComponents{\isacharat}{\kern0pt}pre\ {\isacharequal}{\kern0pt}\ invalid{\isachardoublequoteclose}\isadelimproof
\endisadelimproof
\isanewline}%
\SNIP{lemma:dotBrakeSystem----------------at-pre-strict-2}{%
\isadelimproof
\ \ \endisadelimproof
\isatagproof
\isakeywordONE{by}\isamarkupfalse%
\ {\isacharparenleft}{\kern0pt}rule\ ext{\isacharcomma}{\kern0pt}\ simp\ add{\isacharcolon}{\kern0pt}\ dot{\isacharunderscore}{\kern0pt}accessor\ bot{\isacharunderscore}{\kern0pt}option{\isacharunderscore}{\kern0pt}def\ invalid{\isacharunderscore}{\kern0pt}def{\isacharparenright}{\kern0pt}\endisatagproof
\isadelimproof
\endisadelimproof
}%
\SNIP{lemma:dotBrakeCaliper----------def-mono-0}{%
\setisabellecontext{Brake{\isacharunderscore}{\kern0pt}System}%
\isakeywordONE{lemma}\isamarkupfalse%
\ dot\isactrlsub B\isactrlsub r\isactrlsub a\isactrlsub k\isactrlsub e\isactrlsub C\isactrlsub a\isactrlsub l\isactrlsub i\isactrlsub p\isactrlsub e\isactrlsub r{\isasymB}{\isasymR}{\isasymA}{\isasymK}{\isasymE}{\isasymP}{\isasymA}{\isasymD}{\isasymS}{\isacharunderscore}{\kern0pt}def{\isacharunderscore}{\kern0pt}mono{\isacharcolon}{\kern0pt}\isanewline}%
\SNIP{lemma:dotBrakeCaliper----------def-mono-1}{%
\ \ \isakeywordTWO{fixes}\isanewline}%
\SNIP{lemma:dotBrakeCaliper----------def-mono-2}{%
\ \ \ \ X\ {\isacharcolon}{\kern0pt}{\isacharcolon}{\kern0pt}\ {\isachardoublequoteopen}BrakeCaliper{\isachardoublequoteclose}\ \isakeywordTWO{and}\isanewline}%
\SNIP{lemma:dotBrakeCaliper----------def-mono-3}{%
\ \ \ \ {\isasymtau}\ {\isacharcolon}{\kern0pt}{\isacharcolon}{\kern0pt}\ {\isachardoublequoteopen}{\isasymAA}\ st{\isachardoublequoteclose}\isanewline}%
\SNIP{lemma:dotBrakeCaliper----------def-mono-4}{%
\ \ \isakeywordTWO{shows}\ {\isachardoublequoteopen}{\isasymtau}\ {\isasymTurnstile}\ {\isasymdelta}{\isacharparenleft}{\kern0pt}X\ {\isachardot}{\kern0pt}brakePads{\isacharparenright}{\kern0pt}\ {\isasymLongrightarrow}\ {\isasymtau}\ {\isasymTurnstile}\ {\isasymdelta}{\isacharparenleft}{\kern0pt}X{\isacharparenright}{\kern0pt}{\isachardoublequoteclose}\isadelimproof
\endisadelimproof
\isanewline}%
\SNIP{lemma:dotBrakeCaliper----------def-mono-5}{%
\isadelimproof
\ \ \endisadelimproof
\isatagproof
\isakeywordONE{apply}\isamarkupfalse%
{\isacharparenleft}{\kern0pt}case{\isacharunderscore}{\kern0pt}tac\ {\isachardoublequoteopen}{\isasymtau}\ {\isasymTurnstile}\ {\isacharparenleft}{\kern0pt}X\ {\isasymtriangleq}\ invalid{\isacharparenright}{\kern0pt}{\isachardoublequoteclose}{\isacharparenright}{\kern0pt}%
\endisatagproof
\isanewline}%
\SNIP{lemma:dotBrakeCaliper----------def-mono-6}{%
\isatagproof
\ \ \isakeywordONE{apply}\isamarkupfalse%
{\isacharparenleft}{\kern0pt}insert\ StrongEq{\isacharunderscore}{\kern0pt}L{\isacharunderscore}{\kern0pt}subst{\isadigit{2}}{\isacharbrackleft}{\kern0pt}\isakeywordTWO{where}%
\endisatagproof
\isanewline}%
\SNIP{lemma:dotBrakeCaliper----------def-mono-7}{%
\isatagproof
\ \ \ \ \ \ \ \ \ \ P\ {\isacharequal}{\kern0pt}\ {\isachardoublequoteopen}{\isacharparenleft}{\kern0pt}{\isasymlambda}\ x{\isacharcolon}{\kern0pt}{\isacharcolon}{\kern0pt}BrakeCaliper{\isachardot}{\kern0pt}\ {\isacharparenleft}{\kern0pt}{\isasymdelta}\ {\isacharparenleft}{\kern0pt}x\ {\isachardot}{\kern0pt}brakePads{\isacharparenright}{\kern0pt}{\isacharparenright}{\kern0pt}{\isacharparenright}{\kern0pt}{\isachardoublequoteclose}\ \isakeywordTWO{and}%
\endisatagproof
\isanewline}%
\SNIP{lemma:dotBrakeCaliper----------def-mono-8}{%
\isatagproof
\ \ \ \ \ \ \ \ \ \ {\isasymtau}\ {\isacharequal}{\kern0pt}\ {\isachardoublequoteopen}{\isasymtau}{\isachardoublequoteclose}\ \isakeywordTWO{and}\ x\ {\isacharequal}{\kern0pt}\ {\isachardoublequoteopen}X{\isachardoublequoteclose}\ \isakeywordTWO{and}\ y\ {\isacharequal}{\kern0pt}\ {\isachardoublequoteopen}invalid{\isachardoublequoteclose}{\isacharbrackright}{\kern0pt}{\isacharparenright}{\kern0pt}%
\endisatagproof
\isanewline}%
\SNIP{lemma:dotBrakeCaliper----------def-mono-9}{%
\isatagproof
\ \ \isakeywordONE{apply}\isamarkupfalse%
{\isacharparenleft}{\kern0pt}simp{\isacharcomma}{\kern0pt}\ case{\isacharunderscore}{\kern0pt}tac\ {\isachardoublequoteopen}{\isasymtau}\ {\isasymTurnstile}\ {\isacharparenleft}{\kern0pt}X\ {\isasymtriangleq}\ null{\isacharparenright}{\kern0pt}{\isachardoublequoteclose}{\isacharparenright}{\kern0pt}%
\endisatagproof
\isanewline}%
\SNIP{lemma:dotBrakeCaliper----------def-mono-10}{%
\isatagproof
\ \ \isakeywordONE{apply}\isamarkupfalse%
{\isacharparenleft}{\kern0pt}insert\ StrongEq{\isacharunderscore}{\kern0pt}L{\isacharunderscore}{\kern0pt}subst{\isadigit{2}}{\isacharbrackleft}{\kern0pt}\isakeywordTWO{where}%
\endisatagproof
\isanewline}%
\SNIP{lemma:dotBrakeCaliper----------def-mono-11}{%
\isatagproof
\ \ \ \ \ \ \ \ \ \ P\ {\isacharequal}{\kern0pt}\ {\isachardoublequoteopen}{\isacharparenleft}{\kern0pt}{\isasymlambda}\ x{\isacharcolon}{\kern0pt}{\isacharcolon}{\kern0pt}BrakeCaliper{\isachardot}{\kern0pt}\ {\isacharparenleft}{\kern0pt}{\isasymdelta}\ {\isacharparenleft}{\kern0pt}x\ {\isachardot}{\kern0pt}brakePads{\isacharparenright}{\kern0pt}{\isacharparenright}{\kern0pt}{\isacharparenright}{\kern0pt}{\isachardoublequoteclose}\ \isakeywordTWO{and}%
\endisatagproof
\isanewline}%
\SNIP{lemma:dotBrakeCaliper----------def-mono-12}{%
\isatagproof
\ \ \ \ \ \ \ \ \ \ {\isasymtau}\ {\isacharequal}{\kern0pt}\ {\isachardoublequoteopen}{\isasymtau}{\isachardoublequoteclose}\ \isakeywordTWO{and}\ x\ {\isacharequal}{\kern0pt}\ {\isachardoublequoteopen}X{\isachardoublequoteclose}\ \isakeywordTWO{and}\ y\ {\isacharequal}{\kern0pt}\ {\isachardoublequoteopen}null{\isachardoublequoteclose}{\isacharbrackright}{\kern0pt}{\isacharparenright}{\kern0pt}%
\endisatagproof
\isanewline}%
\SNIP{lemma:dotBrakeCaliper----------def-mono-13}{%
\isatagproof
\ \ \isakeywordONE{by}\isamarkupfalse%
{\isacharparenleft}{\kern0pt}simp{\isacharcomma}{\kern0pt}\ simp\ add{\isacharcolon}{\kern0pt}\ defined{\isacharunderscore}{\kern0pt}split{\isacharparenright}{\kern0pt}\endisatagproof
\isadelimproof
\endisadelimproof
}%
\SNIP{lemma:dotNamespace-----------def-mono-0}{%
\setisabellecontext{Brake{\isacharunderscore}{\kern0pt}System}%
\isakeywordONE{lemma}\isamarkupfalse%
\ dot\isactrlsub N\isactrlsub a\isactrlsub m\isactrlsub e\isactrlsub s\isactrlsub p\isactrlsub a\isactrlsub c\isactrlsub e{\isasymP}{\isasymA}{\isasymR}{\isasymA}{\isasymM}{\isasymE}{\isasymT}{\isasymE}{\isasymR}{\isasymS}{\isacharunderscore}{\kern0pt}def{\isacharunderscore}{\kern0pt}mono{\isacharcolon}{\kern0pt}\isanewline}%
\SNIP{lemma:dotNamespace-----------def-mono-1}{%
\ \ \isakeywordTWO{fixes}\isanewline}%
\SNIP{lemma:dotNamespace-----------def-mono-2}{%
\ \ \ \ X\ {\isacharcolon}{\kern0pt}{\isacharcolon}{\kern0pt}\ {\isachardoublequoteopen}Namespace{\isachardoublequoteclose}\ \isakeywordTWO{and}\isanewline}%
\SNIP{lemma:dotNamespace-----------def-mono-3}{%
\ \ \ \ {\isasymtau}\ {\isacharcolon}{\kern0pt}{\isacharcolon}{\kern0pt}\ {\isachardoublequoteopen}{\isasymAA}\ st{\isachardoublequoteclose}\isanewline}%
\SNIP{lemma:dotNamespace-----------def-mono-4}{%
\ \ \isakeywordTWO{shows}\ {\isachardoublequoteopen}{\isasymtau}\ {\isasymTurnstile}\ {\isasymdelta}{\isacharparenleft}{\kern0pt}X\ {\isachardot}{\kern0pt}parameters{\isacharparenright}{\kern0pt}\ {\isasymLongrightarrow}\ {\isasymtau}\ {\isasymTurnstile}\ {\isasymdelta}{\isacharparenleft}{\kern0pt}X{\isacharparenright}{\kern0pt}{\isachardoublequoteclose}\isadelimproof
\endisadelimproof
\isanewline}%
\SNIP{lemma:dotNamespace-----------def-mono-5}{%
\isadelimproof
\ \ \endisadelimproof
\isatagproof
\isakeywordONE{apply}\isamarkupfalse%
{\isacharparenleft}{\kern0pt}case{\isacharunderscore}{\kern0pt}tac\ {\isachardoublequoteopen}{\isasymtau}\ {\isasymTurnstile}\ {\isacharparenleft}{\kern0pt}X\ {\isasymtriangleq}\ invalid{\isacharparenright}{\kern0pt}{\isachardoublequoteclose}{\isacharparenright}{\kern0pt}%
\endisatagproof
\isanewline}%
\SNIP{lemma:dotNamespace-----------def-mono-6}{%
\isatagproof
\ \ \isakeywordONE{apply}\isamarkupfalse%
{\isacharparenleft}{\kern0pt}insert\ StrongEq{\isacharunderscore}{\kern0pt}L{\isacharunderscore}{\kern0pt}subst{\isadigit{2}}{\isacharbrackleft}{\kern0pt}\isakeywordTWO{where}%
\endisatagproof
\isanewline}%
\SNIP{lemma:dotNamespace-----------def-mono-7}{%
\isatagproof
\ \ \ \ \ \ \ \ \ \ P\ {\isacharequal}{\kern0pt}\ {\isachardoublequoteopen}{\isacharparenleft}{\kern0pt}{\isasymlambda}\ x{\isacharcolon}{\kern0pt}{\isacharcolon}{\kern0pt}Namespace{\isachardot}{\kern0pt}\ {\isacharparenleft}{\kern0pt}{\isasymdelta}\ {\isacharparenleft}{\kern0pt}x\ {\isachardot}{\kern0pt}parameters{\isacharparenright}{\kern0pt}{\isacharparenright}{\kern0pt}{\isacharparenright}{\kern0pt}{\isachardoublequoteclose}\ \isakeywordTWO{and}%
\endisatagproof
\isanewline}%
\SNIP{lemma:dotNamespace-----------def-mono-8}{%
\isatagproof
\ \ \ \ \ \ \ \ \ \ {\isasymtau}\ {\isacharequal}{\kern0pt}\ {\isachardoublequoteopen}{\isasymtau}{\isachardoublequoteclose}\ \isakeywordTWO{and}\ x\ {\isacharequal}{\kern0pt}\ {\isachardoublequoteopen}X{\isachardoublequoteclose}\ \isakeywordTWO{and}\ y\ {\isacharequal}{\kern0pt}\ {\isachardoublequoteopen}invalid{\isachardoublequoteclose}{\isacharbrackright}{\kern0pt}{\isacharparenright}{\kern0pt}%
\endisatagproof
\isanewline}%
\SNIP{lemma:dotNamespace-----------def-mono-9}{%
\isatagproof
\ \ \isakeywordONE{apply}\isamarkupfalse%
{\isacharparenleft}{\kern0pt}simp{\isacharcomma}{\kern0pt}\ case{\isacharunderscore}{\kern0pt}tac\ {\isachardoublequoteopen}{\isasymtau}\ {\isasymTurnstile}\ {\isacharparenleft}{\kern0pt}X\ {\isasymtriangleq}\ null{\isacharparenright}{\kern0pt}{\isachardoublequoteclose}{\isacharparenright}{\kern0pt}%
\endisatagproof
\isanewline}%
\SNIP{lemma:dotNamespace-----------def-mono-10}{%
\isatagproof
\ \ \isakeywordONE{apply}\isamarkupfalse%
{\isacharparenleft}{\kern0pt}insert\ StrongEq{\isacharunderscore}{\kern0pt}L{\isacharunderscore}{\kern0pt}subst{\isadigit{2}}{\isacharbrackleft}{\kern0pt}\isakeywordTWO{where}%
\endisatagproof
\isanewline}%
\SNIP{lemma:dotNamespace-----------def-mono-11}{%
\isatagproof
\ \ \ \ \ \ \ \ \ \ P\ {\isacharequal}{\kern0pt}\ {\isachardoublequoteopen}{\isacharparenleft}{\kern0pt}{\isasymlambda}\ x{\isacharcolon}{\kern0pt}{\isacharcolon}{\kern0pt}Namespace{\isachardot}{\kern0pt}\ {\isacharparenleft}{\kern0pt}{\isasymdelta}\ {\isacharparenleft}{\kern0pt}x\ {\isachardot}{\kern0pt}parameters{\isacharparenright}{\kern0pt}{\isacharparenright}{\kern0pt}{\isacharparenright}{\kern0pt}{\isachardoublequoteclose}\ \isakeywordTWO{and}%
\endisatagproof
\isanewline}%
\SNIP{lemma:dotNamespace-----------def-mono-12}{%
\isatagproof
\ \ \ \ \ \ \ \ \ \ {\isasymtau}\ {\isacharequal}{\kern0pt}\ {\isachardoublequoteopen}{\isasymtau}{\isachardoublequoteclose}\ \isakeywordTWO{and}\ x\ {\isacharequal}{\kern0pt}\ {\isachardoublequoteopen}X{\isachardoublequoteclose}\ \isakeywordTWO{and}\ y\ {\isacharequal}{\kern0pt}\ {\isachardoublequoteopen}null{\isachardoublequoteclose}{\isacharbrackright}{\kern0pt}{\isacharparenright}{\kern0pt}%
\endisatagproof
\isanewline}%
\SNIP{lemma:dotNamespace-----------def-mono-13}{%
\isatagproof
\ \ \isakeywordONE{by}\isamarkupfalse%
{\isacharparenleft}{\kern0pt}simp{\isacharcomma}{\kern0pt}\ simp\ add{\isacharcolon}{\kern0pt}\ defined{\isacharunderscore}{\kern0pt}split{\isacharparenright}{\kern0pt}\endisatagproof
\isadelimproof
\endisadelimproof
}%
\SNIP{lemma:dotCAD-Model-----------def-mono-0}{%
\setisabellecontext{Brake{\isacharunderscore}{\kern0pt}System}%
\isakeywordONE{lemma}\isamarkupfalse%
\ dot\isactrlsub C\isactrlsub A\isactrlsub D\isactrlsub {\isacharunderscore}{\kern0pt}\isactrlsub M\isactrlsub o\isactrlsub d\isactrlsub e\isactrlsub l{\isasymN}{\isasymA}{\isasymM}{\isasymE}{\isasymS}{\isasymP}{\isasymA}{\isasymC}{\isasymE}{\isasymS}{\isacharunderscore}{\kern0pt}def{\isacharunderscore}{\kern0pt}mono{\isacharcolon}{\kern0pt}\isanewline}%
\SNIP{lemma:dotCAD-Model-----------def-mono-1}{%
\ \ \isakeywordTWO{fixes}\isanewline}%
\SNIP{lemma:dotCAD-Model-----------def-mono-2}{%
\ \ \ \ X\ {\isacharcolon}{\kern0pt}{\isacharcolon}{\kern0pt}\ {\isachardoublequoteopen}CAD{\isacharunderscore}{\kern0pt}Model{\isachardoublequoteclose}\ \isakeywordTWO{and}\isanewline}%
\SNIP{lemma:dotCAD-Model-----------def-mono-3}{%
\ \ \ \ {\isasymtau}\ {\isacharcolon}{\kern0pt}{\isacharcolon}{\kern0pt}\ {\isachardoublequoteopen}{\isasymAA}\ st{\isachardoublequoteclose}\isanewline}%
\SNIP{lemma:dotCAD-Model-----------def-mono-4}{%
\ \ \isakeywordTWO{shows}\ {\isachardoublequoteopen}{\isasymtau}\ {\isasymTurnstile}\ {\isasymdelta}{\isacharparenleft}{\kern0pt}X\ {\isachardot}{\kern0pt}namespaces{\isacharparenright}{\kern0pt}\ {\isasymLongrightarrow}\ {\isasymtau}\ {\isasymTurnstile}\ {\isasymdelta}{\isacharparenleft}{\kern0pt}X{\isacharparenright}{\kern0pt}{\isachardoublequoteclose}\isadelimproof
\endisadelimproof
\isanewline}%
\SNIP{lemma:dotCAD-Model-----------def-mono-5}{%
\isadelimproof
\ \ \endisadelimproof
\isatagproof
\isakeywordONE{apply}\isamarkupfalse%
{\isacharparenleft}{\kern0pt}case{\isacharunderscore}{\kern0pt}tac\ {\isachardoublequoteopen}{\isasymtau}\ {\isasymTurnstile}\ {\isacharparenleft}{\kern0pt}X\ {\isasymtriangleq}\ invalid{\isacharparenright}{\kern0pt}{\isachardoublequoteclose}{\isacharparenright}{\kern0pt}%
\endisatagproof
\isanewline}%
\SNIP{lemma:dotCAD-Model-----------def-mono-6}{%
\isatagproof
\ \ \isakeywordONE{apply}\isamarkupfalse%
{\isacharparenleft}{\kern0pt}insert\ StrongEq{\isacharunderscore}{\kern0pt}L{\isacharunderscore}{\kern0pt}subst{\isadigit{2}}{\isacharbrackleft}{\kern0pt}\isakeywordTWO{where}%
\endisatagproof
\isanewline}%
\SNIP{lemma:dotCAD-Model-----------def-mono-7}{%
\isatagproof
\ \ \ \ \ \ \ \ \ \ P\ {\isacharequal}{\kern0pt}\ {\isachardoublequoteopen}{\isacharparenleft}{\kern0pt}{\isasymlambda}\ x{\isacharcolon}{\kern0pt}{\isacharcolon}{\kern0pt}CAD{\isacharunderscore}{\kern0pt}Model{\isachardot}{\kern0pt}\ {\isacharparenleft}{\kern0pt}{\isasymdelta}\ {\isacharparenleft}{\kern0pt}x\ {\isachardot}{\kern0pt}namespaces{\isacharparenright}{\kern0pt}{\isacharparenright}{\kern0pt}{\isacharparenright}{\kern0pt}{\isachardoublequoteclose}\ \isakeywordTWO{and}%
\endisatagproof
\isanewline}%
\SNIP{lemma:dotCAD-Model-----------def-mono-8}{%
\isatagproof
\ \ \ \ \ \ \ \ \ \ {\isasymtau}\ {\isacharequal}{\kern0pt}\ {\isachardoublequoteopen}{\isasymtau}{\isachardoublequoteclose}\ \isakeywordTWO{and}\ x\ {\isacharequal}{\kern0pt}\ {\isachardoublequoteopen}X{\isachardoublequoteclose}\ \isakeywordTWO{and}\ y\ {\isacharequal}{\kern0pt}\ {\isachardoublequoteopen}invalid{\isachardoublequoteclose}{\isacharbrackright}{\kern0pt}{\isacharparenright}{\kern0pt}%
\endisatagproof
\isanewline}%
\SNIP{lemma:dotCAD-Model-----------def-mono-9}{%
\isatagproof
\ \ \isakeywordONE{apply}\isamarkupfalse%
{\isacharparenleft}{\kern0pt}simp{\isacharcomma}{\kern0pt}\ case{\isacharunderscore}{\kern0pt}tac\ {\isachardoublequoteopen}{\isasymtau}\ {\isasymTurnstile}\ {\isacharparenleft}{\kern0pt}X\ {\isasymtriangleq}\ null{\isacharparenright}{\kern0pt}{\isachardoublequoteclose}{\isacharparenright}{\kern0pt}%
\endisatagproof
\isanewline}%
\SNIP{lemma:dotCAD-Model-----------def-mono-10}{%
\isatagproof
\ \ \isakeywordONE{apply}\isamarkupfalse%
{\isacharparenleft}{\kern0pt}insert\ StrongEq{\isacharunderscore}{\kern0pt}L{\isacharunderscore}{\kern0pt}subst{\isadigit{2}}{\isacharbrackleft}{\kern0pt}\isakeywordTWO{where}%
\endisatagproof
\isanewline}%
\SNIP{lemma:dotCAD-Model-----------def-mono-11}{%
\isatagproof
\ \ \ \ \ \ \ \ \ \ P\ {\isacharequal}{\kern0pt}\ {\isachardoublequoteopen}{\isacharparenleft}{\kern0pt}{\isasymlambda}\ x{\isacharcolon}{\kern0pt}{\isacharcolon}{\kern0pt}CAD{\isacharunderscore}{\kern0pt}Model{\isachardot}{\kern0pt}\ {\isacharparenleft}{\kern0pt}{\isasymdelta}\ {\isacharparenleft}{\kern0pt}x\ {\isachardot}{\kern0pt}namespaces{\isacharparenright}{\kern0pt}{\isacharparenright}{\kern0pt}{\isacharparenright}{\kern0pt}{\isachardoublequoteclose}\ \isakeywordTWO{and}%
\endisatagproof
\isanewline}%
\SNIP{lemma:dotCAD-Model-----------def-mono-12}{%
\isatagproof
\ \ \ \ \ \ \ \ \ \ {\isasymtau}\ {\isacharequal}{\kern0pt}\ {\isachardoublequoteopen}{\isasymtau}{\isachardoublequoteclose}\ \isakeywordTWO{and}\ x\ {\isacharequal}{\kern0pt}\ {\isachardoublequoteopen}X{\isachardoublequoteclose}\ \isakeywordTWO{and}\ y\ {\isacharequal}{\kern0pt}\ {\isachardoublequoteopen}null{\isachardoublequoteclose}{\isacharbrackright}{\kern0pt}{\isacharparenright}{\kern0pt}%
\endisatagproof
\isanewline}%
\SNIP{lemma:dotCAD-Model-----------def-mono-13}{%
\isatagproof
\ \ \isakeywordONE{by}\isamarkupfalse%
{\isacharparenleft}{\kern0pt}simp{\isacharcomma}{\kern0pt}\ simp\ add{\isacharcolon}{\kern0pt}\ defined{\isacharunderscore}{\kern0pt}split{\isacharparenright}{\kern0pt}\endisatagproof
\isadelimproof
\endisadelimproof
}%
\SNIP{lemma:dotBrakeSystem----------------def-mono-0}{%
\setisabellecontext{Brake{\isacharunderscore}{\kern0pt}System}%
\isakeywordONE{lemma}\isamarkupfalse%
\ dot\isactrlsub B\isactrlsub r\isactrlsub a\isactrlsub k\isactrlsub e\isactrlsub S\isactrlsub y\isactrlsub s\isactrlsub t\isactrlsub e\isactrlsub m{\isasymB}{\isasymR}{\isasymA}{\isasymK}{\isasymE}{\isasymC}{\isasymO}{\isasymM}{\isasymP}{\isasymO}{\isasymN}{\isasymE}{\isasymN}{\isasymT}{\isasymS}{\isacharunderscore}{\kern0pt}def{\isacharunderscore}{\kern0pt}mono{\isacharcolon}{\kern0pt}\isanewline}%
\SNIP{lemma:dotBrakeSystem----------------def-mono-1}{%
\ \ \isakeywordTWO{fixes}\isanewline}%
\SNIP{lemma:dotBrakeSystem----------------def-mono-2}{%
\ \ \ \ X\ {\isacharcolon}{\kern0pt}{\isacharcolon}{\kern0pt}\ {\isachardoublequoteopen}BrakeSystem{\isachardoublequoteclose}\ \isakeywordTWO{and}\isanewline}%
\SNIP{lemma:dotBrakeSystem----------------def-mono-3}{%
\ \ \ \ {\isasymtau}\ {\isacharcolon}{\kern0pt}{\isacharcolon}{\kern0pt}\ {\isachardoublequoteopen}{\isasymAA}\ st{\isachardoublequoteclose}\isanewline}%
\SNIP{lemma:dotBrakeSystem----------------def-mono-4}{%
\ \ \isakeywordTWO{shows}\ {\isachardoublequoteopen}{\isasymtau}\ {\isasymTurnstile}\ {\isasymdelta}{\isacharparenleft}{\kern0pt}X\ {\isachardot}{\kern0pt}brakeComponents{\isacharparenright}{\kern0pt}\ {\isasymLongrightarrow}\ {\isasymtau}\ {\isasymTurnstile}\ {\isasymdelta}{\isacharparenleft}{\kern0pt}X{\isacharparenright}{\kern0pt}{\isachardoublequoteclose}\isadelimproof
\endisadelimproof
\isanewline}%
\SNIP{lemma:dotBrakeSystem----------------def-mono-5}{%
\isadelimproof
\ \ \endisadelimproof
\isatagproof
\isakeywordONE{apply}\isamarkupfalse%
{\isacharparenleft}{\kern0pt}case{\isacharunderscore}{\kern0pt}tac\ {\isachardoublequoteopen}{\isasymtau}\ {\isasymTurnstile}\ {\isacharparenleft}{\kern0pt}X\ {\isasymtriangleq}\ invalid{\isacharparenright}{\kern0pt}{\isachardoublequoteclose}{\isacharparenright}{\kern0pt}%
\endisatagproof
\isanewline}%
\SNIP{lemma:dotBrakeSystem----------------def-mono-6}{%
\isatagproof
\ \ \isakeywordONE{apply}\isamarkupfalse%
{\isacharparenleft}{\kern0pt}insert\ StrongEq{\isacharunderscore}{\kern0pt}L{\isacharunderscore}{\kern0pt}subst{\isadigit{2}}{\isacharbrackleft}{\kern0pt}\isakeywordTWO{where}%
\endisatagproof
\isanewline}%
\SNIP{lemma:dotBrakeSystem----------------def-mono-7}{%
\isatagproof
\ \ \ \ \ \ \ \ \ \ P\ {\isacharequal}{\kern0pt}\ {\isachardoublequoteopen}{\isacharparenleft}{\kern0pt}{\isasymlambda}\ x{\isacharcolon}{\kern0pt}{\isacharcolon}{\kern0pt}BrakeSystem{\isachardot}{\kern0pt}\ {\isacharparenleft}{\kern0pt}{\isasymdelta}\ {\isacharparenleft}{\kern0pt}x\ {\isachardot}{\kern0pt}brakeComponents{\isacharparenright}{\kern0pt}{\isacharparenright}{\kern0pt}{\isacharparenright}{\kern0pt}{\isachardoublequoteclose}\ \isakeywordTWO{and}%
\endisatagproof
\isanewline}%
\SNIP{lemma:dotBrakeSystem----------------def-mono-8}{%
\isatagproof
\ \ \ \ \ \ \ \ \ \ {\isasymtau}\ {\isacharequal}{\kern0pt}\ {\isachardoublequoteopen}{\isasymtau}{\isachardoublequoteclose}\ \isakeywordTWO{and}\ x\ {\isacharequal}{\kern0pt}\ {\isachardoublequoteopen}X{\isachardoublequoteclose}\ \isakeywordTWO{and}\ y\ {\isacharequal}{\kern0pt}\ {\isachardoublequoteopen}invalid{\isachardoublequoteclose}{\isacharbrackright}{\kern0pt}{\isacharparenright}{\kern0pt}%
\endisatagproof
\isanewline}%
\SNIP{lemma:dotBrakeSystem----------------def-mono-9}{%
\isatagproof
\ \ \isakeywordONE{apply}\isamarkupfalse%
{\isacharparenleft}{\kern0pt}simp{\isacharcomma}{\kern0pt}\ case{\isacharunderscore}{\kern0pt}tac\ {\isachardoublequoteopen}{\isasymtau}\ {\isasymTurnstile}\ {\isacharparenleft}{\kern0pt}X\ {\isasymtriangleq}\ null{\isacharparenright}{\kern0pt}{\isachardoublequoteclose}{\isacharparenright}{\kern0pt}%
\endisatagproof
\isanewline}%
\SNIP{lemma:dotBrakeSystem----------------def-mono-10}{%
\isatagproof
\ \ \isakeywordONE{apply}\isamarkupfalse%
{\isacharparenleft}{\kern0pt}insert\ StrongEq{\isacharunderscore}{\kern0pt}L{\isacharunderscore}{\kern0pt}subst{\isadigit{2}}{\isacharbrackleft}{\kern0pt}\isakeywordTWO{where}%
\endisatagproof
\isanewline}%
\SNIP{lemma:dotBrakeSystem----------------def-mono-11}{%
\isatagproof
\ \ \ \ \ \ \ \ \ \ P\ {\isacharequal}{\kern0pt}\ {\isachardoublequoteopen}{\isacharparenleft}{\kern0pt}{\isasymlambda}\ x{\isacharcolon}{\kern0pt}{\isacharcolon}{\kern0pt}BrakeSystem{\isachardot}{\kern0pt}\ {\isacharparenleft}{\kern0pt}{\isasymdelta}\ {\isacharparenleft}{\kern0pt}x\ {\isachardot}{\kern0pt}brakeComponents{\isacharparenright}{\kern0pt}{\isacharparenright}{\kern0pt}{\isacharparenright}{\kern0pt}{\isachardoublequoteclose}\ \isakeywordTWO{and}%
\endisatagproof
\isanewline}%
\SNIP{lemma:dotBrakeSystem----------------def-mono-12}{%
\isatagproof
\ \ \ \ \ \ \ \ \ \ {\isasymtau}\ {\isacharequal}{\kern0pt}\ {\isachardoublequoteopen}{\isasymtau}{\isachardoublequoteclose}\ \isakeywordTWO{and}\ x\ {\isacharequal}{\kern0pt}\ {\isachardoublequoteopen}X{\isachardoublequoteclose}\ \isakeywordTWO{and}\ y\ {\isacharequal}{\kern0pt}\ {\isachardoublequoteopen}null{\isachardoublequoteclose}{\isacharbrackright}{\kern0pt}{\isacharparenright}{\kern0pt}%
\endisatagproof
\isanewline}%
\SNIP{lemma:dotBrakeSystem----------------def-mono-13}{%
\isatagproof
\ \ \isakeywordONE{by}\isamarkupfalse%
{\isacharparenleft}{\kern0pt}simp{\isacharcomma}{\kern0pt}\ simp\ add{\isacharcolon}{\kern0pt}\ defined{\isacharunderscore}{\kern0pt}split{\isacharparenright}{\kern0pt}\endisatagproof
\isadelimproof
\endisadelimproof
}%
\SNIP{subsection:7f9df5-0}{%
\setisabellecontext{Brake{\isacharunderscore}{\kern0pt}System}%
\isadelimdocument
\endisadelimdocument
\isatagdocument
Example Heap\isamarkuptrue%
\endisatagdocument
\isadelimdocument
\endisadelimdocument
}%
\SNIP{text:13b953-0}{%
\setisabellecontext{Brake{\isacharunderscore}{\kern0pt}System}%
An example state that suffices for our constraints\isamarkuptrue%
}%
\SNIP{definition:-0-0}{%
\setisabellecontext{Brake{\isacharunderscore}{\kern0pt}System}%
\isakeywordONE{definition}\isamarkupfalse%
\ {\isasymsigma}\isactrlsub {\isadigit{0}}\ {\isacharcolon}{\kern0pt}{\isacharcolon}{\kern0pt}\ {\isachardoublequoteopen}{\isasymAA}\ state{\isachardoublequoteclose}\ \isakeywordTWO{where}\isanewline}%
\SNIP{definition:-0-1}{%
\ \ {\isachardoublequoteopen}{\isasymsigma}\isactrlsub {\isadigit{0}}\ {\isasymequiv}\ {\isasymlparr}heap\ {\isacharequal}{\kern0pt}\ Map{\isachardot}{\kern0pt}empty{\isacharcomma}{\kern0pt}\ assocs\ {\isacharequal}{\kern0pt}\ Map{\isachardot}{\kern0pt}empty{\isasymrparr}{\isachardoublequoteclose}}%
\SNIP{definition:oidBC0-0}{%
\setisabellecontext{Brake{\isacharunderscore}{\kern0pt}System}%
\isakeywordONE{definition}\isamarkupfalse%
\ oid\isactrlsub B\isactrlsub C\isactrlsub {\isadigit{0}}\ {\isacharcolon}{\kern0pt}{\isacharcolon}{\kern0pt}\ {\isachardoublequoteopen}{\isacharprime}{\kern0pt}a{\isacharcolon}{\kern0pt}{\isacharcolon}{\kern0pt}zero{\isachardoublequoteclose}\ \ \ \ \isakeywordTWO{where}\ {\isachardoublequoteopen}oid\isactrlsub B\isactrlsub C\isactrlsub {\isadigit{0}}\ {\isasymequiv}\ \ {\isadigit{0}}{\isachardoublequoteclose}}%
\SNIP{definition:oidBC1-0}{%
\setisabellecontext{Brake{\isacharunderscore}{\kern0pt}System}%
\isakeywordONE{definition}\isamarkupfalse%
\ oid\isactrlsub B\isactrlsub C\isactrlsub {\isadigit{1}}\ {\isacharcolon}{\kern0pt}{\isacharcolon}{\kern0pt}\ {\isachardoublequoteopen}{\isacharprime}{\kern0pt}a{\isacharcolon}{\kern0pt}{\isacharcolon}{\kern0pt}numeral{\isachardoublequoteclose}\ \isakeywordTWO{where}\ {\isachardoublequoteopen}oid\isactrlsub B\isactrlsub C\isactrlsub {\isadigit{1}}\ {\isasymequiv}\ \ {\isadigit{1}}{\isachardoublequoteclose}}%
\SNIP{definition:oidBS0-0}{%
\setisabellecontext{Brake{\isacharunderscore}{\kern0pt}System}%
\isakeywordONE{definition}\isamarkupfalse%
\ oid\isactrlsub B\isactrlsub S\isactrlsub {\isadigit{0}}\ {\isacharcolon}{\kern0pt}{\isacharcolon}{\kern0pt}\ {\isachardoublequoteopen}{\isacharprime}{\kern0pt}a{\isacharcolon}{\kern0pt}{\isacharcolon}{\kern0pt}numeral{\isachardoublequoteclose}\ \isakeywordTWO{where}\ {\isachardoublequoteopen}oid\isactrlsub B\isactrlsub S\isactrlsub {\isadigit{0}}\ {\isasymequiv}\ \ {\isadigit{2}}{\isachardoublequoteclose}}%
\SNIP{definition:oidBS1-0}{%
\setisabellecontext{Brake{\isacharunderscore}{\kern0pt}System}%
\isakeywordONE{definition}\isamarkupfalse%
\ oid\isactrlsub B\isactrlsub S\isactrlsub {\isadigit{1}}\ {\isacharcolon}{\kern0pt}{\isacharcolon}{\kern0pt}\ {\isachardoublequoteopen}{\isacharprime}{\kern0pt}a{\isacharcolon}{\kern0pt}{\isacharcolon}{\kern0pt}numeral{\isachardoublequoteclose}\ \isakeywordTWO{where}\ {\isachardoublequoteopen}oid\isactrlsub B\isactrlsub S\isactrlsub {\isadigit{1}}\ {\isasymequiv}\ \ {\isadigit{3}}{\isachardoublequoteclose}}%
\SNIP{definition:oidSP0-0}{%
\setisabellecontext{Brake{\isacharunderscore}{\kern0pt}System}%
\isakeywordONE{definition}\isamarkupfalse%
\ oid\isactrlsub S\isactrlsub P\isactrlsub {\isadigit{0}}\ {\isacharcolon}{\kern0pt}{\isacharcolon}{\kern0pt}\ {\isachardoublequoteopen}{\isacharprime}{\kern0pt}a{\isacharcolon}{\kern0pt}{\isacharcolon}{\kern0pt}numeral{\isachardoublequoteclose}\ \isakeywordTWO{where}\ {\isachardoublequoteopen}oid\isactrlsub S\isactrlsub P\isactrlsub {\isadigit{0}}\ {\isasymequiv}\ \ {\isadigit{4}}{\isachardoublequoteclose}}%
\SNIP{definition:oidSP1-0}{%
\setisabellecontext{Brake{\isacharunderscore}{\kern0pt}System}%
\isakeywordONE{definition}\isamarkupfalse%
\ oid\isactrlsub S\isactrlsub P\isactrlsub {\isadigit{1}}\ {\isacharcolon}{\kern0pt}{\isacharcolon}{\kern0pt}\ {\isachardoublequoteopen}{\isacharprime}{\kern0pt}a{\isacharcolon}{\kern0pt}{\isacharcolon}{\kern0pt}numeral{\isachardoublequoteclose}\ \isakeywordTWO{where}\ {\isachardoublequoteopen}oid\isactrlsub S\isactrlsub P\isactrlsub {\isadigit{1}}\ {\isasymequiv}\ \ {\isadigit{5}}{\isachardoublequoteclose}}%
\SNIP{definition:oidNP0-0}{%
\setisabellecontext{Brake{\isacharunderscore}{\kern0pt}System}%
\isakeywordONE{definition}\isamarkupfalse%
\ oid\isactrlsub N\isactrlsub P\isactrlsub {\isadigit{0}}\ {\isacharcolon}{\kern0pt}{\isacharcolon}{\kern0pt}\ {\isachardoublequoteopen}{\isacharprime}{\kern0pt}a{\isacharcolon}{\kern0pt}{\isacharcolon}{\kern0pt}numeral{\isachardoublequoteclose}\ \isakeywordTWO{where}\ {\isachardoublequoteopen}oid\isactrlsub N\isactrlsub P\isactrlsub {\isadigit{0}}\ {\isasymequiv}\ \ {\isadigit{6}}{\isachardoublequoteclose}}%
\SNIP{definition:oidNP1-0}{%
\setisabellecontext{Brake{\isacharunderscore}{\kern0pt}System}%
\isakeywordONE{definition}\isamarkupfalse%
\ oid\isactrlsub N\isactrlsub P\isactrlsub {\isadigit{1}}\ {\isacharcolon}{\kern0pt}{\isacharcolon}{\kern0pt}\ {\isachardoublequoteopen}{\isacharprime}{\kern0pt}a{\isacharcolon}{\kern0pt}{\isacharcolon}{\kern0pt}numeral{\isachardoublequoteclose}\ \isakeywordTWO{where}\ {\isachardoublequoteopen}oid\isactrlsub N\isactrlsub P\isactrlsub {\isadigit{1}}\ {\isasymequiv}\ \ {\isadigit{7}}{\isachardoublequoteclose}}%
\SNIP{definition:oidNS0-0}{%
\setisabellecontext{Brake{\isacharunderscore}{\kern0pt}System}%
\isakeywordONE{definition}\isamarkupfalse%
\ oid\isactrlsub N\isactrlsub S\isactrlsub {\isadigit{0}}\ {\isacharcolon}{\kern0pt}{\isacharcolon}{\kern0pt}\ {\isachardoublequoteopen}{\isacharprime}{\kern0pt}a{\isacharcolon}{\kern0pt}{\isacharcolon}{\kern0pt}numeral{\isachardoublequoteclose}\ \isakeywordTWO{where}\ {\isachardoublequoteopen}oid\isactrlsub N\isactrlsub S\isactrlsub {\isadigit{0}}\ {\isasymequiv}\ \ {\isadigit{8}}{\isachardoublequoteclose}}%
\SNIP{definition:oidNS1-0}{%
\setisabellecontext{Brake{\isacharunderscore}{\kern0pt}System}%
\isakeywordONE{definition}\isamarkupfalse%
\ oid\isactrlsub N\isactrlsub S\isactrlsub {\isadigit{1}}\ {\isacharcolon}{\kern0pt}{\isacharcolon}{\kern0pt}\ {\isachardoublequoteopen}{\isacharprime}{\kern0pt}a{\isacharcolon}{\kern0pt}{\isacharcolon}{\kern0pt}numeral{\isachardoublequoteclose}\ \isakeywordTWO{where}\ {\isachardoublequoteopen}oid\isactrlsub N\isactrlsub S\isactrlsub {\isadigit{1}}\ {\isasymequiv}\ \ {\isadigit{9}}{\isachardoublequoteclose}}%
\SNIP{definition:oidNS2-0}{%
\setisabellecontext{Brake{\isacharunderscore}{\kern0pt}System}%
\isakeywordONE{definition}\isamarkupfalse%
\ oid\isactrlsub N\isactrlsub S\isactrlsub {\isadigit{2}}\ {\isacharcolon}{\kern0pt}{\isacharcolon}{\kern0pt}\ {\isachardoublequoteopen}{\isacharprime}{\kern0pt}a{\isacharcolon}{\kern0pt}{\isacharcolon}{\kern0pt}numeral{\isachardoublequoteclose}\ \isakeywordTWO{where}\ {\isachardoublequoteopen}oid\isactrlsub N\isactrlsub S\isactrlsub {\isadigit{2}}\ {\isasymequiv}\ {\isadigit{1}}{\isadigit{0}}{\isachardoublequoteclose}}%
\SNIP{definition:oidNS3-0}{%
\setisabellecontext{Brake{\isacharunderscore}{\kern0pt}System}%
\isakeywordONE{definition}\isamarkupfalse%
\ oid\isactrlsub N\isactrlsub S\isactrlsub {\isadigit{3}}\ {\isacharcolon}{\kern0pt}{\isacharcolon}{\kern0pt}\ {\isachardoublequoteopen}{\isacharprime}{\kern0pt}a{\isacharcolon}{\kern0pt}{\isacharcolon}{\kern0pt}numeral{\isachardoublequoteclose}\ \isakeywordTWO{where}\ {\isachardoublequoteopen}oid\isactrlsub N\isactrlsub S\isactrlsub {\isadigit{3}}\ {\isasymequiv}\ {\isadigit{1}}{\isadigit{1}}{\isachardoublequoteclose}}%
\SNIP{definition:oidCM0-0}{%
\setisabellecontext{Brake{\isacharunderscore}{\kern0pt}System}%
\isakeywordONE{definition}\isamarkupfalse%
\ oid\isactrlsub C\isactrlsub M\isactrlsub {\isadigit{0}}\ {\isacharcolon}{\kern0pt}{\isacharcolon}{\kern0pt}\ {\isachardoublequoteopen}{\isacharprime}{\kern0pt}a{\isacharcolon}{\kern0pt}{\isacharcolon}{\kern0pt}numeral{\isachardoublequoteclose}\ \isakeywordTWO{where}\ {\isachardoublequoteopen}oid\isactrlsub C\isactrlsub M\isactrlsub {\isadigit{0}}\ {\isasymequiv}\ {\isadigit{1}}{\isadigit{2}}{\isachardoublequoteclose}}%
\SNIP{definition:oidCM1-0}{%
\setisabellecontext{Brake{\isacharunderscore}{\kern0pt}System}%
\isakeywordONE{definition}\isamarkupfalse%
\ oid\isactrlsub C\isactrlsub M\isactrlsub {\isadigit{1}}\ {\isacharcolon}{\kern0pt}{\isacharcolon}{\kern0pt}\ {\isachardoublequoteopen}{\isacharprime}{\kern0pt}a{\isacharcolon}{\kern0pt}{\isacharcolon}{\kern0pt}numeral{\isachardoublequoteclose}\ \isakeywordTWO{where}\ {\isachardoublequoteopen}oid\isactrlsub C\isactrlsub M\isactrlsub {\isadigit{1}}\ {\isasymequiv}\ {\isadigit{1}}{\isadigit{3}}{\isachardoublequoteclose}}%
\SNIP{definition:oids-0}{%
\setisabellecontext{Brake{\isacharunderscore}{\kern0pt}System}%
\isakeywordONE{definition}\isamarkupfalse%
\ oids\ {\isacharcolon}{\kern0pt}{\isacharcolon}{\kern0pt}\ {\isachardoublequoteopen}{\isacharprime}{\kern0pt}a{\isacharcolon}{\kern0pt}{\isacharcolon}{\kern0pt}{\isacharbraceleft}{\kern0pt}zero{\isacharcomma}{\kern0pt}numeral{\isacharbraceright}{\kern0pt}\ list{\isachardoublequoteclose}\ \isakeywordTWO{where}\isanewline}%
\SNIP{definition:oids-1}{%
\ \ {\isachardoublequoteopen}oids\ {\isasymequiv}\ {\isacharbrackleft}{\kern0pt}oid\isactrlsub B\isactrlsub C\isactrlsub {\isadigit{0}}{\isacharcomma}{\kern0pt}\ oid\isactrlsub B\isactrlsub C\isactrlsub {\isadigit{1}}{\isacharcomma}{\kern0pt}\ oid\isactrlsub B\isactrlsub S\isactrlsub {\isadigit{0}}{\isacharcomma}{\kern0pt}\ oid\isactrlsub B\isactrlsub S\isactrlsub {\isadigit{1}}{\isacharcomma}{\kern0pt}\ oid\isactrlsub S\isactrlsub P\isactrlsub {\isadigit{0}}{\isacharcomma}{\kern0pt}\ oid\isactrlsub S\isactrlsub P\isactrlsub {\isadigit{1}}{\isacharcomma}{\kern0pt}\isanewline}%
\SNIP{definition:oids-2}{%
\ \ \ \ \ \ \ \ \ \ \ \ oid\isactrlsub N\isactrlsub P\isactrlsub {\isadigit{0}}{\isacharcomma}{\kern0pt}\ oid\isactrlsub N\isactrlsub P\isactrlsub {\isadigit{1}}{\isacharcomma}{\kern0pt}\ oid\isactrlsub N\isactrlsub S\isactrlsub {\isadigit{0}}{\isacharcomma}{\kern0pt}\ oid\isactrlsub N\isactrlsub S\isactrlsub {\isadigit{1}}{\isacharcomma}{\kern0pt}\ oid\isactrlsub N\isactrlsub S\isactrlsub {\isadigit{2}}{\isacharcomma}{\kern0pt}\ oid\isactrlsub N\isactrlsub S\isactrlsub {\isadigit{3}}{\isacharcomma}{\kern0pt}\isanewline}%
\SNIP{definition:oids-3}{%
\ \ \ \ \ \ \ \ \ \ \ \ oid\isactrlsub C\isactrlsub M\isactrlsub {\isadigit{0}}{\isacharcomma}{\kern0pt}\ oid\isactrlsub C\isactrlsub M\isactrlsub {\isadigit{1}}{\isacharbrackright}{\kern0pt}{\isachardoublequoteclose}}%
\SNIP{definition:idBC0-0}{%
\setisabellecontext{Brake{\isacharunderscore}{\kern0pt}System}%
\isakeywordONE{definition}\isamarkupfalse%
\ id\isactrlsub B\isactrlsub C\isactrlsub {\isadigit{0}}\ {\isacharcolon}{\kern0pt}{\isacharcolon}{\kern0pt}\ {\isachardoublequoteopen}string{\isachardoublequoteclose}\ \isakeywordTWO{where}\ {\isachardoublequoteopen}id\isactrlsub B\isactrlsub C\isactrlsub {\isadigit{0}}\ {\isasymequiv}\ {\isacharprime}{\kern0pt}{\isacharprime}{\kern0pt}c{\isadigit{1}}{\isacharprime}{\kern0pt}{\isacharprime}{\kern0pt}{\isachardoublequoteclose}}%
\SNIP{definition:idBC1-0}{%
\setisabellecontext{Brake{\isacharunderscore}{\kern0pt}System}%
\isakeywordONE{definition}\isamarkupfalse%
\ id\isactrlsub B\isactrlsub C\isactrlsub {\isadigit{1}}\ {\isacharcolon}{\kern0pt}{\isacharcolon}{\kern0pt}\ {\isachardoublequoteopen}string{\isachardoublequoteclose}\ \isakeywordTWO{where}\ {\isachardoublequoteopen}id\isactrlsub B\isactrlsub C\isactrlsub {\isadigit{1}}\ {\isasymequiv}\ {\isacharprime}{\kern0pt}{\isacharprime}{\kern0pt}c{\isadigit{2}}{\isacharprime}{\kern0pt}{\isacharprime}{\kern0pt}{\isachardoublequoteclose}}%
\SNIP{definition:idSP0-0}{%
\setisabellecontext{Brake{\isacharunderscore}{\kern0pt}System}%
\isakeywordONE{definition}\isamarkupfalse%
\ id\isactrlsub S\isactrlsub P\isactrlsub {\isadigit{0}}\ {\isacharcolon}{\kern0pt}{\isacharcolon}{\kern0pt}\ {\isachardoublequoteopen}string{\isachardoublequoteclose}\ \isakeywordTWO{where}\ {\isachardoublequoteopen}id\isactrlsub S\isactrlsub P\isactrlsub {\isadigit{0}}\ {\isasymequiv}\ {\isacharprime}{\kern0pt}{\isacharprime}{\kern0pt}p{\isadigit{1}}{\isacharprime}{\kern0pt}{\isacharprime}{\kern0pt}{\isachardoublequoteclose}}%
\SNIP{definition:idSP1-0}{%
\setisabellecontext{Brake{\isacharunderscore}{\kern0pt}System}%
\isakeywordONE{definition}\isamarkupfalse%
\ id\isactrlsub S\isactrlsub P\isactrlsub {\isadigit{1}}\ {\isacharcolon}{\kern0pt}{\isacharcolon}{\kern0pt}\ {\isachardoublequoteopen}string{\isachardoublequoteclose}\ \isakeywordTWO{where}\ {\isachardoublequoteopen}id\isactrlsub S\isactrlsub P\isactrlsub {\isadigit{1}}\ {\isasymequiv}\ {\isacharprime}{\kern0pt}{\isacharprime}{\kern0pt}p{\isadigit{2}}{\isacharprime}{\kern0pt}{\isacharprime}{\kern0pt}{\isachardoublequoteclose}}%
\SNIP{definition:idNP0-0}{%
\setisabellecontext{Brake{\isacharunderscore}{\kern0pt}System}%
\isakeywordONE{definition}\isamarkupfalse%
\ id\isactrlsub N\isactrlsub P\isactrlsub {\isadigit{0}}\ {\isacharcolon}{\kern0pt}{\isacharcolon}{\kern0pt}\ {\isachardoublequoteopen}string{\isachardoublequoteclose}\ \isakeywordTWO{where}\ {\isachardoublequoteopen}id\isactrlsub N\isactrlsub P\isactrlsub {\isadigit{0}}\ {\isasymequiv}\ {\isacharprime}{\kern0pt}{\isacharprime}{\kern0pt}p{\isadigit{3}}{\isacharprime}{\kern0pt}{\isacharprime}{\kern0pt}{\isachardoublequoteclose}}%
\SNIP{definition:idNP1-0}{%
\setisabellecontext{Brake{\isacharunderscore}{\kern0pt}System}%
\isakeywordONE{definition}\isamarkupfalse%
\ id\isactrlsub N\isactrlsub P\isactrlsub {\isadigit{1}}\ {\isacharcolon}{\kern0pt}{\isacharcolon}{\kern0pt}\ {\isachardoublequoteopen}string{\isachardoublequoteclose}\ \isakeywordTWO{where}\ {\isachardoublequoteopen}id\isactrlsub N\isactrlsub P\isactrlsub {\isadigit{1}}\ {\isasymequiv}\ {\isacharprime}{\kern0pt}{\isacharprime}{\kern0pt}p{\isadigit{4}}{\isacharprime}{\kern0pt}{\isacharprime}{\kern0pt}{\isachardoublequoteclose}}%
\SNIP{definition:idNS0-0}{%
\setisabellecontext{Brake{\isacharunderscore}{\kern0pt}System}%
\isakeywordONE{definition}\isamarkupfalse%
\ id\isactrlsub N\isactrlsub S\isactrlsub {\isadigit{0}}\ {\isacharcolon}{\kern0pt}{\isacharcolon}{\kern0pt}\ {\isachardoublequoteopen}string{\isachardoublequoteclose}\ \isakeywordTWO{where}\ {\isachardoublequoteopen}id\isactrlsub N\isactrlsub S\isactrlsub {\isadigit{0}}\ {\isasymequiv}\ {\isacharprime}{\kern0pt}{\isacharprime}{\kern0pt}n{\isadigit{1}}{\isacharprime}{\kern0pt}{\isacharprime}{\kern0pt}{\isachardoublequoteclose}}%
\SNIP{definition:idNS1-0}{%
\setisabellecontext{Brake{\isacharunderscore}{\kern0pt}System}%
\isakeywordONE{definition}\isamarkupfalse%
\ id\isactrlsub N\isactrlsub S\isactrlsub {\isadigit{1}}\ {\isacharcolon}{\kern0pt}{\isacharcolon}{\kern0pt}\ {\isachardoublequoteopen}string{\isachardoublequoteclose}\ \isakeywordTWO{where}\ {\isachardoublequoteopen}id\isactrlsub N\isactrlsub S\isactrlsub {\isadigit{1}}\ {\isasymequiv}\ {\isacharprime}{\kern0pt}{\isacharprime}{\kern0pt}n{\isadigit{2}}{\isacharprime}{\kern0pt}{\isacharprime}{\kern0pt}{\isachardoublequoteclose}}%
\SNIP{definition:idNS2-0}{%
\setisabellecontext{Brake{\isacharunderscore}{\kern0pt}System}%
\isakeywordONE{definition}\isamarkupfalse%
\ id\isactrlsub N\isactrlsub S\isactrlsub {\isadigit{2}}\ {\isacharcolon}{\kern0pt}{\isacharcolon}{\kern0pt}\ {\isachardoublequoteopen}string{\isachardoublequoteclose}\ \isakeywordTWO{where}\ {\isachardoublequoteopen}id\isactrlsub N\isactrlsub S\isactrlsub {\isadigit{2}}\ {\isasymequiv}\ {\isacharprime}{\kern0pt}{\isacharprime}{\kern0pt}n{\isadigit{3}}{\isacharprime}{\kern0pt}{\isacharprime}{\kern0pt}{\isachardoublequoteclose}}%
\SNIP{definition:idNS3-0}{%
\setisabellecontext{Brake{\isacharunderscore}{\kern0pt}System}%
\isakeywordONE{definition}\isamarkupfalse%
\ id\isactrlsub N\isactrlsub S\isactrlsub {\isadigit{3}}\ {\isacharcolon}{\kern0pt}{\isacharcolon}{\kern0pt}\ {\isachardoublequoteopen}string{\isachardoublequoteclose}\ \isakeywordTWO{where}\ {\isachardoublequoteopen}id\isactrlsub N\isactrlsub S\isactrlsub {\isadigit{3}}\ {\isasymequiv}\ {\isacharprime}{\kern0pt}{\isacharprime}{\kern0pt}n{\isadigit{4}}{\isacharprime}{\kern0pt}{\isacharprime}{\kern0pt}{\isachardoublequoteclose}}%
\SNIP{definition:idCM0-0}{%
\setisabellecontext{Brake{\isacharunderscore}{\kern0pt}System}%
\isakeywordONE{definition}\isamarkupfalse%
\ id\isactrlsub C\isactrlsub M\isactrlsub {\isadigit{0}}\ {\isacharcolon}{\kern0pt}{\isacharcolon}{\kern0pt}\ {\isachardoublequoteopen}string{\isachardoublequoteclose}\ \isakeywordTWO{where}\ {\isachardoublequoteopen}id\isactrlsub C\isactrlsub M\isactrlsub {\isadigit{0}}\ {\isasymequiv}\ {\isacharprime}{\kern0pt}{\isacharprime}{\kern0pt}m{\isadigit{1}}{\isacharprime}{\kern0pt}{\isacharprime}{\kern0pt}{\isachardoublequoteclose}}%
\SNIP{definition:idCM1-0}{%
\setisabellecontext{Brake{\isacharunderscore}{\kern0pt}System}%
\isakeywordONE{definition}\isamarkupfalse%
\ id\isactrlsub C\isactrlsub M\isactrlsub {\isadigit{1}}\ {\isacharcolon}{\kern0pt}{\isacharcolon}{\kern0pt}\ {\isachardoublequoteopen}string{\isachardoublequoteclose}\ \isakeywordTWO{where}\ {\isachardoublequoteopen}id\isactrlsub C\isactrlsub M\isactrlsub {\isadigit{1}}\ {\isasymequiv}\ {\isacharprime}{\kern0pt}{\isacharprime}{\kern0pt}m{\isadigit{2}}{\isacharprime}{\kern0pt}{\isacharprime}{\kern0pt}{\isachardoublequoteclose}}%
\SNIP{definition:ids-0}{%
\setisabellecontext{Brake{\isacharunderscore}{\kern0pt}System}%
\isakeywordONE{definition}\isamarkupfalse%
\ ids\ \ {\isacharcolon}{\kern0pt}{\isacharcolon}{\kern0pt}\ {\isachardoublequoteopen}string\ list{\isachardoublequoteclose}\ \isakeywordTWO{where}\isanewline}%
\SNIP{definition:ids-1}{%
\ \ {\isachardoublequoteopen}ids\ {\isasymequiv}\ {\isacharbrackleft}{\kern0pt}id\isactrlsub B\isactrlsub C\isactrlsub {\isadigit{0}}{\isacharcomma}{\kern0pt}\ id\isactrlsub B\isactrlsub C\isactrlsub {\isadigit{1}}{\isacharcomma}{\kern0pt}\ id\isactrlsub S\isactrlsub P\isactrlsub {\isadigit{0}}{\isacharcomma}{\kern0pt}\ id\isactrlsub S\isactrlsub P\isactrlsub {\isadigit{1}}{\isacharcomma}{\kern0pt}\ id\isactrlsub N\isactrlsub P\isactrlsub {\isadigit{0}}{\isacharcomma}{\kern0pt}\ id\isactrlsub N\isactrlsub P\isactrlsub {\isadigit{1}}{\isacharcomma}{\kern0pt}\isanewline}%
\SNIP{definition:ids-2}{%
\ \ \ \ \ \ \ \ \ \ \ \ id\isactrlsub N\isactrlsub S\isactrlsub {\isadigit{0}}{\isacharcomma}{\kern0pt}\ id\isactrlsub N\isactrlsub S\isactrlsub {\isadigit{1}}{\isacharcomma}{\kern0pt}\ id\isactrlsub N\isactrlsub S\isactrlsub {\isadigit{2}}{\isacharcomma}{\kern0pt}\ id\isactrlsub N\isactrlsub S\isactrlsub {\isadigit{3}}{\isacharcomma}{\kern0pt}\ id\isactrlsub C\isactrlsub M\isactrlsub {\isadigit{0}}{\isacharcomma}{\kern0pt}\ id\isactrlsub C\isactrlsub M\isactrlsub {\isadigit{1}}{\isacharbrackright}{\kern0pt}{\isachardoublequoteclose}}%
\SNIP{definition:stBC0-0}{%
\setisabellecontext{Brake{\isacharunderscore}{\kern0pt}System}%
\isakeywordONE{definition}\isamarkupfalse%
\ st\isactrlsub B\isactrlsub C\isactrlsub {\isadigit{0}}\ {\isacharcolon}{\kern0pt}{\isacharcolon}{\kern0pt}\ {\isachardoublequoteopen}string{\isachardoublequoteclose}\ \isakeywordTWO{where}\ {\isachardoublequoteopen}st\isactrlsub B\isactrlsub C\isactrlsub {\isadigit{0}}\ {\isasymequiv}\ {\isacharprime}{\kern0pt}{\isacharprime}{\kern0pt}t{\isadigit{1}}{\isacharprime}{\kern0pt}{\isacharprime}{\kern0pt}{\isachardoublequoteclose}}%
\SNIP{definition:stBC1-0}{%
\setisabellecontext{Brake{\isacharunderscore}{\kern0pt}System}%
\isakeywordONE{definition}\isamarkupfalse%
\ st\isactrlsub B\isactrlsub C\isactrlsub {\isadigit{1}}\ {\isacharcolon}{\kern0pt}{\isacharcolon}{\kern0pt}\ {\isachardoublequoteopen}string{\isachardoublequoteclose}\ \isakeywordTWO{where}\ {\isachardoublequoteopen}st\isactrlsub B\isactrlsub C\isactrlsub {\isadigit{1}}\ {\isasymequiv}\ {\isacharprime}{\kern0pt}{\isacharprime}{\kern0pt}t{\isadigit{2}}{\isacharprime}{\kern0pt}{\isacharprime}{\kern0pt}{\isachardoublequoteclose}}%
\SNIP{definition:stBS0-0}{%
\setisabellecontext{Brake{\isacharunderscore}{\kern0pt}System}%
\isakeywordONE{definition}\isamarkupfalse%
\ st\isactrlsub B\isactrlsub S\isactrlsub {\isadigit{0}}\ {\isacharcolon}{\kern0pt}{\isacharcolon}{\kern0pt}\ {\isachardoublequoteopen}string{\isachardoublequoteclose}\ \isakeywordTWO{where}\ {\isachardoublequoteopen}st\isactrlsub B\isactrlsub S\isactrlsub {\isadigit{0}}\ {\isasymequiv}\ {\isacharprime}{\kern0pt}{\isacharprime}{\kern0pt}t{\isadigit{3}}{\isacharprime}{\kern0pt}{\isacharprime}{\kern0pt}{\isachardoublequoteclose}}%
\SNIP{definition:stBS1-0}{%
\setisabellecontext{Brake{\isacharunderscore}{\kern0pt}System}%
\isakeywordONE{definition}\isamarkupfalse%
\ st\isactrlsub B\isactrlsub S\isactrlsub {\isadigit{1}}\ {\isacharcolon}{\kern0pt}{\isacharcolon}{\kern0pt}\ {\isachardoublequoteopen}string{\isachardoublequoteclose}\ \isakeywordTWO{where}\ {\isachardoublequoteopen}st\isactrlsub B\isactrlsub S\isactrlsub {\isadigit{1}}\ {\isasymequiv}\ {\isacharprime}{\kern0pt}{\isacharprime}{\kern0pt}t{\isadigit{4}}{\isacharprime}{\kern0pt}{\isacharprime}{\kern0pt}{\isachardoublequoteclose}}%
\SNIP{definition:specificationTypes-0}{%
\setisabellecontext{Brake{\isacharunderscore}{\kern0pt}System}%
\isakeywordONE{definition}\isamarkupfalse%
\ specificationTypes\ {\isacharcolon}{\kern0pt}{\isacharcolon}{\kern0pt}\ {\isachardoublequoteopen}string\ list{\isachardoublequoteclose}\ \isakeywordTWO{where}\isanewline}%
\SNIP{definition:specificationTypes-1}{%
\ \ {\isachardoublequoteopen}specificationTypes\ {\isasymequiv}\ {\isacharbrackleft}{\kern0pt}st\isactrlsub B\isactrlsub C\isactrlsub {\isadigit{0}}{\isacharcomma}{\kern0pt}\ st\isactrlsub B\isactrlsub C\isactrlsub {\isadigit{1}}{\isacharcomma}{\kern0pt}\ st\isactrlsub B\isactrlsub S\isactrlsub {\isadigit{0}}{\isacharcomma}{\kern0pt}\ st\isactrlsub B\isactrlsub S\isactrlsub {\isadigit{1}}{\isacharbrackright}{\kern0pt}{\isachardoublequoteclose}}%
\SNIP{definition:on0-0}{%
\setisabellecontext{Brake{\isacharunderscore}{\kern0pt}System}%
\isakeywordONE{definition}\isamarkupfalse%
\ on\isactrlsub {\isadigit{0}}\ {\isacharcolon}{\kern0pt}{\isacharcolon}{\kern0pt}\ {\isachardoublequoteopen}int{\isachardoublequoteclose}\ \isakeywordTWO{where}\ {\isachardoublequoteopen}on\isactrlsub {\isadigit{0}}\ {\isasymequiv}\ {\isadigit{1}}{\isachardoublequoteclose}}%
\SNIP{definition:on1-0}{%
\setisabellecontext{Brake{\isacharunderscore}{\kern0pt}System}%
\isakeywordONE{definition}\isamarkupfalse%
\ on\isactrlsub {\isadigit{1}}\ {\isacharcolon}{\kern0pt}{\isacharcolon}{\kern0pt}\ {\isachardoublequoteopen}int{\isachardoublequoteclose}\ \isakeywordTWO{where}\ {\isachardoublequoteopen}on\isactrlsub {\isadigit{1}}\ {\isasymequiv}\ {\isadigit{2}}{\isachardoublequoteclose}}%
\SNIP{definition:oemNumbers-0}{%
\setisabellecontext{Brake{\isacharunderscore}{\kern0pt}System}%
\isakeywordONE{definition}\isamarkupfalse%
\ oemNumbers\ {\isacharcolon}{\kern0pt}{\isacharcolon}{\kern0pt}\ {\isachardoublequoteopen}int\ list{\isachardoublequoteclose}\ \isakeywordTWO{where}\isanewline}%
\SNIP{definition:oemNumbers-1}{%
\ \ {\isachardoublequoteopen}oemNumbers\ {\isasymequiv}\ {\isacharbrackleft}{\kern0pt}on\isactrlsub {\isadigit{0}}{\isacharcomma}{\kern0pt}\ on\isactrlsub {\isadigit{1}}{\isacharbrackright}{\kern0pt}{\isachardoublequoteclose}}%
\SNIP{definition:fp0-0}{%
\setisabellecontext{Brake{\isacharunderscore}{\kern0pt}System}%
\isakeywordONE{definition}\isamarkupfalse%
\ fp\isactrlsub {\isadigit{0}}\ {\isacharcolon}{\kern0pt}{\isacharcolon}{\kern0pt}\ {\isachardoublequoteopen}string{\isachardoublequoteclose}\ \isakeywordTWO{where}\ {\isachardoublequoteopen}fp\isactrlsub {\isadigit{0}}\ {\isasymequiv}\ {\isacharprime}{\kern0pt}{\isacharprime}{\kern0pt}f{\isadigit{1}}{\isacharprime}{\kern0pt}{\isacharprime}{\kern0pt}{\isachardoublequoteclose}}%
\SNIP{definition:fp1-0}{%
\setisabellecontext{Brake{\isacharunderscore}{\kern0pt}System}%
\isakeywordONE{definition}\isamarkupfalse%
\ fp\isactrlsub {\isadigit{1}}\ {\isacharcolon}{\kern0pt}{\isacharcolon}{\kern0pt}\ {\isachardoublequoteopen}string{\isachardoublequoteclose}\ \isakeywordTWO{where}\ {\isachardoublequoteopen}fp\isactrlsub {\isadigit{1}}\ {\isasymequiv}\ {\isacharprime}{\kern0pt}{\isacharprime}{\kern0pt}f{\isadigit{2}}{\isacharprime}{\kern0pt}{\isacharprime}{\kern0pt}{\isachardoublequoteclose}}%
\SNIP{definition:fittingPositions-0}{%
\setisabellecontext{Brake{\isacharunderscore}{\kern0pt}System}%
\isakeywordONE{definition}\isamarkupfalse%
\ fittingPositions\ {\isacharcolon}{\kern0pt}{\isacharcolon}{\kern0pt}\ {\isachardoublequoteopen}string\ list{\isachardoublequoteclose}\ \isakeywordTWO{where}\isanewline}%
\SNIP{definition:fittingPositions-1}{%
\ \ {\isachardoublequoteopen}fittingPositions\ {\isasymequiv}\ {\isacharbrackleft}{\kern0pt}fp\isactrlsub {\isadigit{0}}{\isacharcomma}{\kern0pt}\ fp\isactrlsub {\isadigit{1}}{\isacharbrackright}{\kern0pt}{\isachardoublequoteclose}}%
\SNIP{definition:in0-0}{%
\setisabellecontext{Brake{\isacharunderscore}{\kern0pt}System}%
\isakeywordONE{definition}\isamarkupfalse%
\ in\isactrlsub {\isadigit{0}}\ {\isacharcolon}{\kern0pt}{\isacharcolon}{\kern0pt}\ {\isachardoublequoteopen}string{\isachardoublequoteclose}\ \isakeywordTWO{where}\ {\isachardoublequoteopen}in\isactrlsub {\isadigit{0}}\ {\isasymequiv}\ {\isacharprime}{\kern0pt}{\isacharprime}{\kern0pt}i{\isadigit{1}}{\isacharprime}{\kern0pt}{\isacharprime}{\kern0pt}{\isachardoublequoteclose}}%
\SNIP{definition:in1-0}{%
\setisabellecontext{Brake{\isacharunderscore}{\kern0pt}System}%
\isakeywordONE{definition}\isamarkupfalse%
\ in\isactrlsub {\isadigit{1}}\ {\isacharcolon}{\kern0pt}{\isacharcolon}{\kern0pt}\ {\isachardoublequoteopen}string{\isachardoublequoteclose}\ \isakeywordTWO{where}\ {\isachardoublequoteopen}in\isactrlsub {\isadigit{1}}\ {\isasymequiv}\ {\isacharprime}{\kern0pt}{\isacharprime}{\kern0pt}i{\isadigit{2}}{\isacharprime}{\kern0pt}{\isacharprime}{\kern0pt}{\isachardoublequoteclose}}%
\SNIP{definition:instanceNames-0}{%
\setisabellecontext{Brake{\isacharunderscore}{\kern0pt}System}%
\isakeywordONE{definition}\isamarkupfalse%
\ instanceNames\ {\isacharcolon}{\kern0pt}{\isacharcolon}{\kern0pt}\ {\isachardoublequoteopen}string\ list{\isachardoublequoteclose}\ \isakeywordTWO{where}\isanewline}%
\SNIP{definition:instanceNames-1}{%
\ \ {\isachardoublequoteopen}instanceNames\ {\isasymequiv}\ {\isacharbrackleft}{\kern0pt}in\isactrlsub {\isadigit{0}}{\isacharcomma}{\kern0pt}\ in\isactrlsub {\isadigit{1}}{\isacharbrackright}{\kern0pt}{\isachardoublequoteclose}}%
\SNIP{definition:na0-0}{%
\setisabellecontext{Brake{\isacharunderscore}{\kern0pt}System}%
\isakeywordONE{definition}\isamarkupfalse%
\ na\isactrlsub {\isadigit{0}}\ {\isacharcolon}{\kern0pt}{\isacharcolon}{\kern0pt}\ {\isachardoublequoteopen}string{\isachardoublequoteclose}\ \isakeywordTWO{where}\ {\isachardoublequoteopen}na\isactrlsub {\isadigit{0}}\ {\isasymequiv}\ {\isacharprime}{\kern0pt}{\isacharprime}{\kern0pt}n{\isadigit{1}}{\isacharprime}{\kern0pt}{\isacharprime}{\kern0pt}{\isachardoublequoteclose}}%
\SNIP{definition:na1-0}{%
\setisabellecontext{Brake{\isacharunderscore}{\kern0pt}System}%
\isakeywordONE{definition}\isamarkupfalse%
\ na\isactrlsub {\isadigit{1}}\ {\isacharcolon}{\kern0pt}{\isacharcolon}{\kern0pt}\ {\isachardoublequoteopen}string{\isachardoublequoteclose}\ \isakeywordTWO{where}\ {\isachardoublequoteopen}na\isactrlsub {\isadigit{1}}\ {\isasymequiv}\ {\isacharprime}{\kern0pt}{\isacharprime}{\kern0pt}n{\isadigit{2}}{\isacharprime}{\kern0pt}{\isacharprime}{\kern0pt}{\isachardoublequoteclose}}%
\SNIP{definition:na2-0}{%
\setisabellecontext{Brake{\isacharunderscore}{\kern0pt}System}%
\isakeywordONE{definition}\isamarkupfalse%
\ na\isactrlsub {\isadigit{2}}\ {\isacharcolon}{\kern0pt}{\isacharcolon}{\kern0pt}\ {\isachardoublequoteopen}string{\isachardoublequoteclose}\ \isakeywordTWO{where}\ {\isachardoublequoteopen}na\isactrlsub {\isadigit{2}}\ {\isasymequiv}\ {\isacharprime}{\kern0pt}{\isacharprime}{\kern0pt}n{\isadigit{3}}{\isacharprime}{\kern0pt}{\isacharprime}{\kern0pt}{\isachardoublequoteclose}}%
\SNIP{definition:na3-0}{%
\setisabellecontext{Brake{\isacharunderscore}{\kern0pt}System}%
\isakeywordONE{definition}\isamarkupfalse%
\ na\isactrlsub {\isadigit{3}}\ {\isacharcolon}{\kern0pt}{\isacharcolon}{\kern0pt}\ {\isachardoublequoteopen}string{\isachardoublequoteclose}\ \isakeywordTWO{where}\ {\isachardoublequoteopen}na\isactrlsub {\isadigit{3}}\ {\isasymequiv}\ {\isacharprime}{\kern0pt}{\isacharprime}{\kern0pt}n{\isadigit{4}}{\isacharprime}{\kern0pt}{\isacharprime}{\kern0pt}{\isachardoublequoteclose}}%
\SNIP{definition:na4-0}{%
\setisabellecontext{Brake{\isacharunderscore}{\kern0pt}System}%
\isakeywordONE{definition}\isamarkupfalse%
\ na\isactrlsub {\isadigit{4}}\ {\isacharcolon}{\kern0pt}{\isacharcolon}{\kern0pt}\ {\isachardoublequoteopen}string{\isachardoublequoteclose}\ \isakeywordTWO{where}\ {\isachardoublequoteopen}na\isactrlsub {\isadigit{4}}\ {\isasymequiv}\ {\isacharprime}{\kern0pt}{\isacharprime}{\kern0pt}n{\isadigit{5}}{\isacharprime}{\kern0pt}{\isacharprime}{\kern0pt}{\isachardoublequoteclose}}%
\SNIP{definition:na5-0}{%
\setisabellecontext{Brake{\isacharunderscore}{\kern0pt}System}%
\isakeywordONE{definition}\isamarkupfalse%
\ na\isactrlsub {\isadigit{5}}\ {\isacharcolon}{\kern0pt}{\isacharcolon}{\kern0pt}\ {\isachardoublequoteopen}string{\isachardoublequoteclose}\ \isakeywordTWO{where}\ {\isachardoublequoteopen}na\isactrlsub {\isadigit{5}}\ {\isasymequiv}\ {\isacharprime}{\kern0pt}{\isacharprime}{\kern0pt}n{\isadigit{6}}{\isacharprime}{\kern0pt}{\isacharprime}{\kern0pt}{\isachardoublequoteclose}}%
\SNIP{definition:na6-0}{%
\setisabellecontext{Brake{\isacharunderscore}{\kern0pt}System}%
\isakeywordONE{definition}\isamarkupfalse%
\ na\isactrlsub {\isadigit{6}}\ {\isacharcolon}{\kern0pt}{\isacharcolon}{\kern0pt}\ {\isachardoublequoteopen}string{\isachardoublequoteclose}\ \isakeywordTWO{where}\ {\isachardoublequoteopen}na\isactrlsub {\isadigit{6}}\ {\isasymequiv}\ {\isacharprime}{\kern0pt}{\isacharprime}{\kern0pt}n{\isadigit{7}}{\isacharprime}{\kern0pt}{\isacharprime}{\kern0pt}{\isachardoublequoteclose}}%
\SNIP{definition:na7-0}{%
\setisabellecontext{Brake{\isacharunderscore}{\kern0pt}System}%
\isakeywordONE{definition}\isamarkupfalse%
\ na\isactrlsub {\isadigit{7}}\ {\isacharcolon}{\kern0pt}{\isacharcolon}{\kern0pt}\ {\isachardoublequoteopen}string{\isachardoublequoteclose}\ \isakeywordTWO{where}\ {\isachardoublequoteopen}na\isactrlsub {\isadigit{7}}\ {\isasymequiv}\ {\isacharprime}{\kern0pt}{\isacharprime}{\kern0pt}n{\isadigit{8}}{\isacharprime}{\kern0pt}{\isacharprime}{\kern0pt}{\isachardoublequoteclose}}%
\SNIP{definition:names-0}{%
\setisabellecontext{Brake{\isacharunderscore}{\kern0pt}System}%
\isakeywordONE{definition}\isamarkupfalse%
\ names\ {\isacharcolon}{\kern0pt}{\isacharcolon}{\kern0pt}\ {\isachardoublequoteopen}string\ list{\isachardoublequoteclose}\ \isakeywordTWO{where}\isanewline}%
\SNIP{definition:names-1}{%
\ \ {\isachardoublequoteopen}names\ {\isasymequiv}\ {\isacharbrackleft}{\kern0pt}na\isactrlsub {\isadigit{0}}{\isacharcomma}{\kern0pt}\ na\isactrlsub {\isadigit{1}}{\isacharcomma}{\kern0pt}\ na\isactrlsub {\isadigit{2}}{\isacharcomma}{\kern0pt}\ na\isactrlsub {\isadigit{3}}{\isacharcomma}{\kern0pt}\ na\isactrlsub {\isadigit{4}}{\isacharcomma}{\kern0pt}\ na\isactrlsub {\isadigit{5}}{\isacharcomma}{\kern0pt}\ na\isactrlsub {\isadigit{6}}{\isacharcomma}{\kern0pt}\ na\isactrlsub {\isadigit{7}}{\isacharbrackright}{\kern0pt}{\isachardoublequoteclose}}%
\SNIP{definition:de0-0}{%
\setisabellecontext{Brake{\isacharunderscore}{\kern0pt}System}%
\isakeywordONE{definition}\isamarkupfalse%
\ de\isactrlsub {\isadigit{0}}\ {\isacharcolon}{\kern0pt}{\isacharcolon}{\kern0pt}\ {\isachardoublequoteopen}string{\isachardoublequoteclose}\ \isakeywordTWO{where}\ {\isachardoublequoteopen}de\isactrlsub {\isadigit{0}}\ {\isasymequiv}\ {\isacharprime}{\kern0pt}{\isacharprime}{\kern0pt}d{\isadigit{1}}{\isacharprime}{\kern0pt}{\isacharprime}{\kern0pt}{\isachardoublequoteclose}}%
\SNIP{definition:de1-0}{%
\setisabellecontext{Brake{\isacharunderscore}{\kern0pt}System}%
\isakeywordONE{definition}\isamarkupfalse%
\ de\isactrlsub {\isadigit{1}}\ {\isacharcolon}{\kern0pt}{\isacharcolon}{\kern0pt}\ {\isachardoublequoteopen}string{\isachardoublequoteclose}\ \isakeywordTWO{where}\ {\isachardoublequoteopen}de\isactrlsub {\isadigit{1}}\ {\isasymequiv}\ {\isacharprime}{\kern0pt}{\isacharprime}{\kern0pt}d{\isadigit{2}}{\isacharprime}{\kern0pt}{\isacharprime}{\kern0pt}{\isachardoublequoteclose}}%
\SNIP{definition:de2-0}{%
\setisabellecontext{Brake{\isacharunderscore}{\kern0pt}System}%
\isakeywordONE{definition}\isamarkupfalse%
\ de\isactrlsub {\isadigit{2}}\ {\isacharcolon}{\kern0pt}{\isacharcolon}{\kern0pt}\ {\isachardoublequoteopen}string{\isachardoublequoteclose}\ \isakeywordTWO{where}\ {\isachardoublequoteopen}de\isactrlsub {\isadigit{2}}\ {\isasymequiv}\ {\isacharprime}{\kern0pt}{\isacharprime}{\kern0pt}d{\isadigit{3}}{\isacharprime}{\kern0pt}{\isacharprime}{\kern0pt}{\isachardoublequoteclose}}%
\SNIP{definition:de3-0}{%
\setisabellecontext{Brake{\isacharunderscore}{\kern0pt}System}%
\isakeywordONE{definition}\isamarkupfalse%
\ de\isactrlsub {\isadigit{3}}\ {\isacharcolon}{\kern0pt}{\isacharcolon}{\kern0pt}\ {\isachardoublequoteopen}string{\isachardoublequoteclose}\ \isakeywordTWO{where}\ {\isachardoublequoteopen}de\isactrlsub {\isadigit{3}}\ {\isasymequiv}\ {\isacharprime}{\kern0pt}{\isacharprime}{\kern0pt}d{\isadigit{4}}{\isacharprime}{\kern0pt}{\isacharprime}{\kern0pt}{\isachardoublequoteclose}}%
\SNIP{definition:de4-0}{%
\setisabellecontext{Brake{\isacharunderscore}{\kern0pt}System}%
\isakeywordONE{definition}\isamarkupfalse%
\ de\isactrlsub {\isadigit{4}}\ {\isacharcolon}{\kern0pt}{\isacharcolon}{\kern0pt}\ {\isachardoublequoteopen}string{\isachardoublequoteclose}\ \isakeywordTWO{where}\ {\isachardoublequoteopen}de\isactrlsub {\isadigit{4}}\ {\isasymequiv}\ {\isacharprime}{\kern0pt}{\isacharprime}{\kern0pt}d{\isadigit{5}}{\isacharprime}{\kern0pt}{\isacharprime}{\kern0pt}{\isachardoublequoteclose}}%
\SNIP{definition:de5-0}{%
\setisabellecontext{Brake{\isacharunderscore}{\kern0pt}System}%
\isakeywordONE{definition}\isamarkupfalse%
\ de\isactrlsub {\isadigit{5}}\ {\isacharcolon}{\kern0pt}{\isacharcolon}{\kern0pt}\ {\isachardoublequoteopen}string{\isachardoublequoteclose}\ \isakeywordTWO{where}\ {\isachardoublequoteopen}de\isactrlsub {\isadigit{5}}\ {\isasymequiv}\ {\isacharprime}{\kern0pt}{\isacharprime}{\kern0pt}d{\isadigit{6}}{\isacharprime}{\kern0pt}{\isacharprime}{\kern0pt}{\isachardoublequoteclose}}%
\SNIP{definition:de6-0}{%
\setisabellecontext{Brake{\isacharunderscore}{\kern0pt}System}%
\isakeywordONE{definition}\isamarkupfalse%
\ de\isactrlsub {\isadigit{6}}\ {\isacharcolon}{\kern0pt}{\isacharcolon}{\kern0pt}\ {\isachardoublequoteopen}string{\isachardoublequoteclose}\ \isakeywordTWO{where}\ {\isachardoublequoteopen}de\isactrlsub {\isadigit{6}}\ {\isasymequiv}\ {\isacharprime}{\kern0pt}{\isacharprime}{\kern0pt}d{\isadigit{7}}{\isacharprime}{\kern0pt}{\isacharprime}{\kern0pt}{\isachardoublequoteclose}}%
\SNIP{definition:de7-0}{%
\setisabellecontext{Brake{\isacharunderscore}{\kern0pt}System}%
\isakeywordONE{definition}\isamarkupfalse%
\ de\isactrlsub {\isadigit{7}}\ {\isacharcolon}{\kern0pt}{\isacharcolon}{\kern0pt}\ {\isachardoublequoteopen}string{\isachardoublequoteclose}\ \isakeywordTWO{where}\ {\isachardoublequoteopen}de\isactrlsub {\isadigit{7}}\ {\isasymequiv}\ {\isacharprime}{\kern0pt}{\isacharprime}{\kern0pt}d{\isadigit{8}}{\isacharprime}{\kern0pt}{\isacharprime}{\kern0pt}{\isachardoublequoteclose}}%
\SNIP{definition:descriptions-0}{%
\setisabellecontext{Brake{\isacharunderscore}{\kern0pt}System}%
\isakeywordONE{definition}\isamarkupfalse%
\ descriptions\ {\isacharcolon}{\kern0pt}{\isacharcolon}{\kern0pt}\ {\isachardoublequoteopen}string\ list{\isachardoublequoteclose}\ \isakeywordTWO{where}\isanewline}%
\SNIP{definition:descriptions-1}{%
\ \ {\isachardoublequoteopen}descriptions\ {\isasymequiv}\ {\isacharbrackleft}{\kern0pt}de\isactrlsub {\isadigit{0}}{\isacharcomma}{\kern0pt}\ de\isactrlsub {\isadigit{1}}{\isacharcomma}{\kern0pt}\ de\isactrlsub {\isadigit{2}}{\isacharcomma}{\kern0pt}\ de\isactrlsub {\isadigit{3}}{\isacharcomma}{\kern0pt}\ de\isactrlsub {\isadigit{4}}{\isacharcomma}{\kern0pt}\ de\isactrlsub {\isadigit{5}}{\isacharcomma}{\kern0pt}\ de\isactrlsub {\isadigit{6}}{\isacharcomma}{\kern0pt}\ de\isactrlsub {\isadigit{7}}{\isacharbrackright}{\kern0pt}{\isachardoublequoteclose}}%
\SNIP{definition:va0-0}{%
\setisabellecontext{Brake{\isacharunderscore}{\kern0pt}System}%
\isakeywordONE{definition}\isamarkupfalse%
\ va\isactrlsub {\isadigit{0}}\ {\isacharcolon}{\kern0pt}{\isacharcolon}{\kern0pt}\ {\isachardoublequoteopen}string{\isachardoublequoteclose}\ \isakeywordTWO{where}\ {\isachardoublequoteopen}va\isactrlsub {\isadigit{0}}\ {\isasymequiv}\ {\isacharprime}{\kern0pt}{\isacharprime}{\kern0pt}v{\isadigit{1}}{\isacharprime}{\kern0pt}{\isacharprime}{\kern0pt}{\isachardoublequoteclose}}%
\SNIP{definition:va1-0}{%
\setisabellecontext{Brake{\isacharunderscore}{\kern0pt}System}%
\isakeywordONE{definition}\isamarkupfalse%
\ va\isactrlsub {\isadigit{1}}\ {\isacharcolon}{\kern0pt}{\isacharcolon}{\kern0pt}\ {\isachardoublequoteopen}string{\isachardoublequoteclose}\ \isakeywordTWO{where}\ {\isachardoublequoteopen}va\isactrlsub {\isadigit{1}}\ {\isasymequiv}\ {\isacharprime}{\kern0pt}{\isacharprime}{\kern0pt}v{\isadigit{2}}{\isacharprime}{\kern0pt}{\isacharprime}{\kern0pt}{\isachardoublequoteclose}}%
\SNIP{definition:va2-0}{%
\setisabellecontext{Brake{\isacharunderscore}{\kern0pt}System}%
\isakeywordONE{definition}\isamarkupfalse%
\ va\isactrlsub {\isadigit{2}}\ {\isacharcolon}{\kern0pt}{\isacharcolon}{\kern0pt}\ {\isachardoublequoteopen}real{\isachardoublequoteclose}\ \ \ \isakeywordTWO{where}\ {\isachardoublequoteopen}va\isactrlsub {\isadigit{2}}\ {\isasymequiv}\ {\isadigit{1}}{\isachardot}{\kern0pt}{\isadigit{0}}{\isachardoublequoteclose}}%
\SNIP{definition:va3-0}{%
\setisabellecontext{Brake{\isacharunderscore}{\kern0pt}System}%
\isakeywordONE{definition}\isamarkupfalse%
\ va\isactrlsub {\isadigit{3}}\ {\isacharcolon}{\kern0pt}{\isacharcolon}{\kern0pt}\ {\isachardoublequoteopen}real{\isachardoublequoteclose}\ \ \ \isakeywordTWO{where}\ {\isachardoublequoteopen}va\isactrlsub {\isadigit{3}}\ {\isasymequiv}\ {\isadigit{2}}{\isachardot}{\kern0pt}{\isadigit{0}}{\isachardoublequoteclose}}%
\SNIP{definition:string-values-0}{%
\setisabellecontext{Brake{\isacharunderscore}{\kern0pt}System}%
\isakeywordONE{definition}\isamarkupfalse%
\ string{\isacharunderscore}{\kern0pt}values\ {\isacharcolon}{\kern0pt}{\isacharcolon}{\kern0pt}\ {\isachardoublequoteopen}string\ list{\isachardoublequoteclose}\ \isakeywordTWO{where}\isanewline}%
\SNIP{definition:string-values-1}{%
\ \ {\isachardoublequoteopen}string{\isacharunderscore}{\kern0pt}values\ {\isasymequiv}\ {\isacharbrackleft}{\kern0pt}va\isactrlsub {\isadigit{0}}{\isacharcomma}{\kern0pt}\ va\isactrlsub {\isadigit{1}}{\isacharbrackright}{\kern0pt}{\isachardoublequoteclose}}%
\SNIP{definition:numeric-values-0}{%
\setisabellecontext{Brake{\isacharunderscore}{\kern0pt}System}%
\isakeywordONE{definition}\isamarkupfalse%
\ numeric{\isacharunderscore}{\kern0pt}values\ {\isacharcolon}{\kern0pt}{\isacharcolon}{\kern0pt}\ {\isachardoublequoteopen}real\ list{\isachardoublequoteclose}\ \isakeywordTWO{where}\isanewline}%
\SNIP{definition:numeric-values-1}{%
\ \ {\isachardoublequoteopen}numeric{\isacharunderscore}{\kern0pt}values\ {\isasymequiv}\ {\isacharbrackleft}{\kern0pt}va\isactrlsub {\isadigit{2}}{\isacharcomma}{\kern0pt}\ va\isactrlsub {\isadigit{3}}{\isacharbrackright}{\kern0pt}{\isachardoublequoteclose}}%
\SNIP{definition:un0-0}{%
\setisabellecontext{Brake{\isacharunderscore}{\kern0pt}System}%
\isakeywordONE{definition}\isamarkupfalse%
\ un\isactrlsub {\isadigit{0}}\ {\isacharcolon}{\kern0pt}{\isacharcolon}{\kern0pt}\ {\isachardoublequoteopen}string{\isachardoublequoteclose}\ \isakeywordTWO{where}\ {\isachardoublequoteopen}un\isactrlsub {\isadigit{0}}\ {\isasymequiv}\ {\isacharprime}{\kern0pt}{\isacharprime}{\kern0pt}u{\isadigit{1}}{\isacharprime}{\kern0pt}{\isacharprime}{\kern0pt}{\isachardoublequoteclose}}%
\SNIP{definition:un1-0}{%
\setisabellecontext{Brake{\isacharunderscore}{\kern0pt}System}%
\isakeywordONE{definition}\isamarkupfalse%
\ un\isactrlsub {\isadigit{1}}\ {\isacharcolon}{\kern0pt}{\isacharcolon}{\kern0pt}\ {\isachardoublequoteopen}string{\isachardoublequoteclose}\ \isakeywordTWO{where}\ {\isachardoublequoteopen}un\isactrlsub {\isadigit{1}}\ {\isasymequiv}\ {\isacharprime}{\kern0pt}{\isacharprime}{\kern0pt}u{\isadigit{2}}{\isacharprime}{\kern0pt}{\isacharprime}{\kern0pt}{\isachardoublequoteclose}}%
\SNIP{definition:un2-0}{%
\setisabellecontext{Brake{\isacharunderscore}{\kern0pt}System}%
\isakeywordONE{definition}\isamarkupfalse%
\ un\isactrlsub {\isadigit{2}}\ {\isacharcolon}{\kern0pt}{\isacharcolon}{\kern0pt}\ {\isachardoublequoteopen}string{\isachardoublequoteclose}\ \isakeywordTWO{where}\ {\isachardoublequoteopen}un\isactrlsub {\isadigit{2}}\ {\isasymequiv}\ {\isacharprime}{\kern0pt}{\isacharprime}{\kern0pt}u{\isadigit{3}}{\isacharprime}{\kern0pt}{\isacharprime}{\kern0pt}{\isachardoublequoteclose}}%
\SNIP{definition:un3-0}{%
\setisabellecontext{Brake{\isacharunderscore}{\kern0pt}System}%
\isakeywordONE{definition}\isamarkupfalse%
\ un\isactrlsub {\isadigit{3}}\ {\isacharcolon}{\kern0pt}{\isacharcolon}{\kern0pt}\ {\isachardoublequoteopen}string{\isachardoublequoteclose}\ \isakeywordTWO{where}\ {\isachardoublequoteopen}un\isactrlsub {\isadigit{3}}\ {\isasymequiv}\ {\isacharprime}{\kern0pt}{\isacharprime}{\kern0pt}u{\isadigit{4}}{\isacharprime}{\kern0pt}{\isacharprime}{\kern0pt}{\isachardoublequoteclose}}%
\SNIP{definition:units-0}{%
\setisabellecontext{Brake{\isacharunderscore}{\kern0pt}System}%
\isakeywordONE{definition}\isamarkupfalse%
\ units\ {\isacharcolon}{\kern0pt}{\isacharcolon}{\kern0pt}\ {\isachardoublequoteopen}string\ list{\isachardoublequoteclose}\ \isakeywordTWO{where}\isanewline}%
\SNIP{definition:units-1}{%
\ \ {\isachardoublequoteopen}units\ {\isasymequiv}\ {\isacharbrackleft}{\kern0pt}un\isactrlsub {\isadigit{0}}{\isacharcomma}{\kern0pt}\ un\isactrlsub {\isadigit{1}}{\isacharcomma}{\kern0pt}\ un\isactrlsub {\isadigit{2}}{\isacharcomma}{\kern0pt}\ un\isactrlsub {\isadigit{3}}{\isacharbrackright}{\kern0pt}{\isachardoublequoteclose}}%
\SNIP{definition:brakecomponent1-0}{%
\setisabellecontext{Brake{\isacharunderscore}{\kern0pt}System}%
\isakeywordONE{definition}\isamarkupfalse%
\ brakecomponent\isactrlsub {\isadigit{1}}\ {\isacharcolon}{\kern0pt}{\isacharcolon}{\kern0pt}\ {\isachardoublequoteopen}{\isasymT}\isactrlsub B\isactrlsub r\isactrlsub a\isactrlsub k\isactrlsub e\isactrlsub C\isactrlsub o\isactrlsub m\isactrlsub p\isactrlsub o\isactrlsub n\isactrlsub e\isactrlsub n\isactrlsub t{\isachardoublequoteclose}\ \isakeywordTWO{where}\isanewline}%
\SNIP{definition:brakecomponent1-1}{%
\ \ {\isachardoublequoteopen}brakecomponent\isactrlsub {\isadigit{1}}\ {\isasymequiv}\ mk\isactrlsub B\isactrlsub r\isactrlsub a\isactrlsub k\isactrlsub e\isactrlsub C\isactrlsub o\isactrlsub m\isactrlsub p\isactrlsub o\isactrlsub n\isactrlsub e\isactrlsub n\isactrlsub t\ oid\isactrlsub B\isactrlsub C\isactrlsub {\isadigit{0}}\ {\isasymlfloor}st\isactrlsub B\isactrlsub C\isactrlsub {\isadigit{0}}{\isasymrfloor}\ {\isasymlfloor}on\isactrlsub {\isadigit{0}}{\isasymrfloor}\ {\isasymlfloor}fp\isactrlsub {\isadigit{0}}{\isasymrfloor}\ {\isasymlfloor}id\isactrlsub B\isactrlsub C\isactrlsub {\isadigit{0}}{\isasymrfloor}{\isachardoublequoteclose}}%
\SNIP{definition:brakecomponent2-0}{%
\setisabellecontext{Brake{\isacharunderscore}{\kern0pt}System}%
\isakeywordONE{definition}\isamarkupfalse%
\ brakecomponent\isactrlsub {\isadigit{2}}\ {\isacharcolon}{\kern0pt}{\isacharcolon}{\kern0pt}\ {\isachardoublequoteopen}{\isasymT}\isactrlsub B\isactrlsub r\isactrlsub a\isactrlsub k\isactrlsub e\isactrlsub C\isactrlsub o\isactrlsub m\isactrlsub p\isactrlsub o\isactrlsub n\isactrlsub e\isactrlsub n\isactrlsub t{\isachardoublequoteclose}\ \isakeywordTWO{where}\isanewline}%
\SNIP{definition:brakecomponent2-1}{%
\ \ {\isachardoublequoteopen}brakecomponent\isactrlsub {\isadigit{2}}\ {\isasymequiv}\ mk\isactrlsub B\isactrlsub r\isactrlsub a\isactrlsub k\isactrlsub e\isactrlsub C\isactrlsub o\isactrlsub m\isactrlsub p\isactrlsub o\isactrlsub n\isactrlsub e\isactrlsub n\isactrlsub t\ oid\isactrlsub B\isactrlsub C\isactrlsub {\isadigit{1}}\ {\isasymlfloor}st\isactrlsub B\isactrlsub C\isactrlsub {\isadigit{1}}{\isasymrfloor}\ {\isasymlfloor}on\isactrlsub {\isadigit{1}}{\isasymrfloor}\ {\isasymlfloor}fp\isactrlsub {\isadigit{1}}{\isasymrfloor}\ {\isasymlfloor}id\isactrlsub B\isactrlsub C\isactrlsub {\isadigit{1}}{\isasymrfloor}{\isachardoublequoteclose}}%
\SNIP{definition:cad-model1-0}{%
\setisabellecontext{Brake{\isacharunderscore}{\kern0pt}System}%
\isakeywordONE{definition}\isamarkupfalse%
\ cad{\isacharunderscore}{\kern0pt}model\isactrlsub {\isadigit{1}}\ {\isacharcolon}{\kern0pt}{\isacharcolon}{\kern0pt}\ {\isachardoublequoteopen}{\isasymT}\isactrlsub C\isactrlsub A\isactrlsub D\isactrlsub {\isacharunderscore}{\kern0pt}\isactrlsub M\isactrlsub o\isactrlsub d\isactrlsub e\isactrlsub l{\isachardoublequoteclose}\ \isakeywordTWO{where}\isanewline}%
\SNIP{definition:cad-model1-1}{%
\ \ {\isachardoublequoteopen}cad{\isacharunderscore}{\kern0pt}model\isactrlsub {\isadigit{1}}\ {\isasymequiv}\ mk\isactrlsub C\isactrlsub A\isactrlsub D\isactrlsub {\isacharunderscore}{\kern0pt}\isactrlsub M\isactrlsub o\isactrlsub d\isactrlsub e\isactrlsub l\ oid\isactrlsub C\isactrlsub M\isactrlsub {\isadigit{0}}\ {\isasymlfloor}id\isactrlsub C\isactrlsub M\isactrlsub {\isadigit{0}}{\isasymrfloor}\ {\isasymlfloor}na\isactrlsub {\isadigit{3}}{\isasymrfloor}{\isachardoublequoteclose}}%
\SNIP{definition:cad-model2-0}{%
\setisabellecontext{Brake{\isacharunderscore}{\kern0pt}System}%
\isakeywordONE{definition}\isamarkupfalse%
\ cad{\isacharunderscore}{\kern0pt}model\isactrlsub {\isadigit{2}}\ {\isacharcolon}{\kern0pt}{\isacharcolon}{\kern0pt}\ {\isachardoublequoteopen}{\isasymT}\isactrlsub C\isactrlsub A\isactrlsub D\isactrlsub {\isacharunderscore}{\kern0pt}\isactrlsub M\isactrlsub o\isactrlsub d\isactrlsub e\isactrlsub l{\isachardoublequoteclose}\ \isakeywordTWO{where}\isanewline}%
\SNIP{definition:cad-model2-1}{%
\ \ {\isachardoublequoteopen}cad{\isacharunderscore}{\kern0pt}model\isactrlsub {\isadigit{2}}\ {\isasymequiv}\ mk\isactrlsub C\isactrlsub A\isactrlsub D\isactrlsub {\isacharunderscore}{\kern0pt}\isactrlsub M\isactrlsub o\isactrlsub d\isactrlsub e\isactrlsub l\ oid\isactrlsub C\isactrlsub M\isactrlsub {\isadigit{1}}\ {\isasymlfloor}id\isactrlsub C\isactrlsub M\isactrlsub {\isadigit{1}}{\isasymrfloor}\ {\isasymlfloor}na\isactrlsub {\isadigit{3}}{\isasymrfloor}{\isachardoublequoteclose}}%
\SNIP{definition:brakesystem1-0}{%
\setisabellecontext{Brake{\isacharunderscore}{\kern0pt}System}%
\isakeywordONE{definition}\isamarkupfalse%
\ brakesystem\isactrlsub {\isadigit{1}}\ {\isacharcolon}{\kern0pt}{\isacharcolon}{\kern0pt}\ {\isachardoublequoteopen}{\isasymT}\isactrlsub B\isactrlsub r\isactrlsub a\isactrlsub k\isactrlsub e\isactrlsub S\isactrlsub y\isactrlsub s\isactrlsub t\isactrlsub e\isactrlsub m{\isachardoublequoteclose}\ \isakeywordTWO{where}\isanewline}%
\SNIP{definition:brakesystem1-1}{%
\ \ {\isachardoublequoteopen}brakesystem\isactrlsub {\isadigit{1}}\ {\isasymequiv}\ mk\isactrlsub B\isactrlsub r\isactrlsub a\isactrlsub k\isactrlsub e\isactrlsub S\isactrlsub y\isactrlsub s\isactrlsub t\isactrlsub e\isactrlsub m\ oid\isactrlsub B\isactrlsub S\isactrlsub {\isadigit{0}}\ {\isasymlfloor}st\isactrlsub B\isactrlsub S\isactrlsub {\isadigit{0}}{\isasymrfloor}\ {\isasymlfloor}in\isactrlsub {\isadigit{0}}{\isasymrfloor}{\isachardoublequoteclose}}%
\SNIP{definition:brakesystem2-0}{%
\setisabellecontext{Brake{\isacharunderscore}{\kern0pt}System}%
\isakeywordONE{definition}\isamarkupfalse%
\ brakesystem\isactrlsub {\isadigit{2}}\ {\isacharcolon}{\kern0pt}{\isacharcolon}{\kern0pt}\ {\isachardoublequoteopen}{\isasymT}\isactrlsub B\isactrlsub r\isactrlsub a\isactrlsub k\isactrlsub e\isactrlsub S\isactrlsub y\isactrlsub s\isactrlsub t\isactrlsub e\isactrlsub m{\isachardoublequoteclose}\ \isakeywordTWO{where}\isanewline}%
\SNIP{definition:brakesystem2-1}{%
\ \ {\isachardoublequoteopen}brakesystem\isactrlsub {\isadigit{2}}\ {\isasymequiv}\ mk\isactrlsub B\isactrlsub r\isactrlsub a\isactrlsub k\isactrlsub e\isactrlsub S\isactrlsub y\isactrlsub s\isactrlsub t\isactrlsub e\isactrlsub m\ oid\isactrlsub B\isactrlsub S\isactrlsub {\isadigit{1}}\ {\isasymlfloor}st\isactrlsub B\isactrlsub S\isactrlsub {\isadigit{1}}{\isasymrfloor}\ {\isasymlfloor}in\isactrlsub {\isadigit{1}}{\isasymrfloor}{\isachardoublequoteclose}}%
\SNIP{definition:parameter1-0}{%
\setisabellecontext{Brake{\isacharunderscore}{\kern0pt}System}%
\isakeywordONE{definition}\isamarkupfalse%
\ parameter\isactrlsub {\isadigit{1}}\ {\isacharcolon}{\kern0pt}{\isacharcolon}{\kern0pt}\ {\isachardoublequoteopen}{\isasymT}\isactrlsub S\isactrlsub t\isactrlsub r\isactrlsub i\isactrlsub n\isactrlsub g\isactrlsub P\isactrlsub a\isactrlsub r\isactrlsub a\isactrlsub m\isactrlsub e\isactrlsub t\isactrlsub e\isactrlsub r{\isachardoublequoteclose}\ \isakeywordTWO{where}\isanewline}%
\SNIP{definition:parameter1-1}{%
\ \ {\isachardoublequoteopen}parameter\isactrlsub {\isadigit{1}}\ {\isasymequiv}\ mk\isactrlsub S\isactrlsub t\isactrlsub r\isactrlsub i\isactrlsub n\isactrlsub g\isactrlsub P\isactrlsub a\isactrlsub r\isactrlsub a\isactrlsub m\isactrlsub e\isactrlsub t\isactrlsub e\isactrlsub r\ oid\isactrlsub S\isactrlsub P\isactrlsub {\isadigit{0}}\ {\isasymlfloor}id\isactrlsub S\isactrlsub P\isactrlsub {\isadigit{0}}{\isasymrfloor}\ {\isasymlfloor}na\isactrlsub {\isadigit{0}}{\isasymrfloor}\ {\isasymlfloor}de\isactrlsub {\isadigit{0}}{\isasymrfloor}\ {\isasymlfloor}va\isactrlsub {\isadigit{0}}{\isasymrfloor}\ {\isasymlfloor}un\isactrlsub {\isadigit{0}}{\isasymrfloor}{\isachardoublequoteclose}}%
\SNIP{definition:parameter2-0}{%
\setisabellecontext{Brake{\isacharunderscore}{\kern0pt}System}%
\isakeywordONE{definition}\isamarkupfalse%
\ parameter\isactrlsub {\isadigit{2}}\ {\isacharcolon}{\kern0pt}{\isacharcolon}{\kern0pt}\ {\isachardoublequoteopen}{\isasymT}\isactrlsub S\isactrlsub t\isactrlsub r\isactrlsub i\isactrlsub n\isactrlsub g\isactrlsub P\isactrlsub a\isactrlsub r\isactrlsub a\isactrlsub m\isactrlsub e\isactrlsub t\isactrlsub e\isactrlsub r{\isachardoublequoteclose}\ \isakeywordTWO{where}\isanewline}%
\SNIP{definition:parameter2-1}{%
\ \ {\isachardoublequoteopen}parameter\isactrlsub {\isadigit{2}}\ {\isasymequiv}\ mk\isactrlsub S\isactrlsub t\isactrlsub r\isactrlsub i\isactrlsub n\isactrlsub g\isactrlsub P\isactrlsub a\isactrlsub r\isactrlsub a\isactrlsub m\isactrlsub e\isactrlsub t\isactrlsub e\isactrlsub r\ oid\isactrlsub S\isactrlsub P\isactrlsub {\isadigit{1}}\ {\isasymlfloor}id\isactrlsub S\isactrlsub P\isactrlsub {\isadigit{1}}{\isasymrfloor}\ {\isasymlfloor}na\isactrlsub {\isadigit{1}}{\isasymrfloor}\ {\isasymlfloor}de\isactrlsub {\isadigit{1}}{\isasymrfloor}\ {\isasymlfloor}va\isactrlsub {\isadigit{1}}{\isasymrfloor}\ {\isasymlfloor}un\isactrlsub {\isadigit{1}}{\isasymrfloor}{\isachardoublequoteclose}}%
\SNIP{definition:parameter3-0}{%
\setisabellecontext{Brake{\isacharunderscore}{\kern0pt}System}%
\isakeywordONE{definition}\isamarkupfalse%
\ parameter\isactrlsub {\isadigit{3}}\ {\isacharcolon}{\kern0pt}{\isacharcolon}{\kern0pt}\ {\isachardoublequoteopen}{\isasymT}\isactrlsub N\isactrlsub u\isactrlsub m\isactrlsub e\isactrlsub r\isactrlsub i\isactrlsub c\isactrlsub P\isactrlsub a\isactrlsub r\isactrlsub a\isactrlsub m\isactrlsub e\isactrlsub t\isactrlsub e\isactrlsub r{\isachardoublequoteclose}\ \isakeywordTWO{where}\isanewline}%
\SNIP{definition:parameter3-1}{%
\ \ {\isachardoublequoteopen}parameter\isactrlsub {\isadigit{3}}\ {\isasymequiv}\ mk\isactrlsub N\isactrlsub u\isactrlsub m\isactrlsub e\isactrlsub r\isactrlsub i\isactrlsub c\isactrlsub P\isactrlsub a\isactrlsub r\isactrlsub a\isactrlsub m\isactrlsub e\isactrlsub t\isactrlsub e\isactrlsub r\ oid\isactrlsub N\isactrlsub P\isactrlsub {\isadigit{0}}\ {\isasymlfloor}id\isactrlsub N\isactrlsub P\isactrlsub {\isadigit{0}}{\isasymrfloor}\ {\isasymlfloor}na\isactrlsub {\isadigit{2}}{\isasymrfloor}\ {\isasymlfloor}de\isactrlsub {\isadigit{2}}{\isasymrfloor}\ {\isasymlfloor}va\isactrlsub {\isadigit{2}}{\isasymrfloor}\ {\isasymlfloor}un\isactrlsub {\isadigit{2}}{\isasymrfloor}{\isachardoublequoteclose}}%
\SNIP{definition:parameter4-0}{%
\setisabellecontext{Brake{\isacharunderscore}{\kern0pt}System}%
\isakeywordONE{definition}\isamarkupfalse%
\ parameter\isactrlsub {\isadigit{4}}\ {\isacharcolon}{\kern0pt}{\isacharcolon}{\kern0pt}\ {\isachardoublequoteopen}{\isasymT}\isactrlsub N\isactrlsub u\isactrlsub m\isactrlsub e\isactrlsub r\isactrlsub i\isactrlsub c\isactrlsub P\isactrlsub a\isactrlsub r\isactrlsub a\isactrlsub m\isactrlsub e\isactrlsub t\isactrlsub e\isactrlsub r{\isachardoublequoteclose}\ \isakeywordTWO{where}\isanewline}%
\SNIP{definition:parameter4-1}{%
\ \ {\isachardoublequoteopen}parameter\isactrlsub {\isadigit{4}}\ {\isasymequiv}\ mk\isactrlsub N\isactrlsub u\isactrlsub m\isactrlsub e\isactrlsub r\isactrlsub i\isactrlsub c\isactrlsub P\isactrlsub a\isactrlsub r\isactrlsub a\isactrlsub m\isactrlsub e\isactrlsub t\isactrlsub e\isactrlsub r\ oid\isactrlsub N\isactrlsub P\isactrlsub {\isadigit{1}}\ {\isasymlfloor}id\isactrlsub N\isactrlsub P\isactrlsub {\isadigit{1}}{\isasymrfloor}\ {\isasymlfloor}na\isactrlsub {\isadigit{3}}{\isasymrfloor}\ {\isasymlfloor}de\isactrlsub {\isadigit{3}}{\isasymrfloor}\ {\isasymlfloor}va\isactrlsub {\isadigit{3}}{\isasymrfloor}\ {\isasymlfloor}un\isactrlsub {\isadigit{3}}{\isasymrfloor}{\isachardoublequoteclose}}%
\SNIP{definition:namespace1-0}{%
\setisabellecontext{Brake{\isacharunderscore}{\kern0pt}System}%
\isakeywordONE{definition}\isamarkupfalse%
\ namespace\isactrlsub {\isadigit{1}}\ {\isacharcolon}{\kern0pt}{\isacharcolon}{\kern0pt}\ {\isachardoublequoteopen}{\isasymT}\isactrlsub N\isactrlsub a\isactrlsub m\isactrlsub e\isactrlsub s\isactrlsub p\isactrlsub a\isactrlsub c\isactrlsub e{\isachardoublequoteclose}\ \isakeywordTWO{where}\isanewline}%
\SNIP{definition:namespace1-1}{%
\ \ {\isachardoublequoteopen}namespace\isactrlsub {\isadigit{1}}\ {\isasymequiv}\ mk\isactrlsub N\isactrlsub a\isactrlsub m\isactrlsub e\isactrlsub s\isactrlsub p\isactrlsub a\isactrlsub c\isactrlsub e\ oid\isactrlsub N\isactrlsub S\isactrlsub {\isadigit{0}}\ {\isasymlfloor}id\isactrlsub N\isactrlsub S\isactrlsub {\isadigit{0}}{\isasymrfloor}\ {\isasymlfloor}na\isactrlsub {\isadigit{4}}{\isasymrfloor}\ {\isasymlfloor}de\isactrlsub {\isadigit{4}}{\isasymrfloor}{\isachardoublequoteclose}}%
\SNIP{definition:namespace2-0}{%
\setisabellecontext{Brake{\isacharunderscore}{\kern0pt}System}%
\isakeywordONE{definition}\isamarkupfalse%
\ namespace\isactrlsub {\isadigit{2}}\ {\isacharcolon}{\kern0pt}{\isacharcolon}{\kern0pt}\ {\isachardoublequoteopen}{\isasymT}\isactrlsub N\isactrlsub a\isactrlsub m\isactrlsub e\isactrlsub s\isactrlsub p\isactrlsub a\isactrlsub c\isactrlsub e{\isachardoublequoteclose}\ \isakeywordTWO{where}\isanewline}%
\SNIP{definition:namespace2-1}{%
\ \ {\isachardoublequoteopen}namespace\isactrlsub {\isadigit{2}}\ {\isasymequiv}\ mk\isactrlsub N\isactrlsub a\isactrlsub m\isactrlsub e\isactrlsub s\isactrlsub p\isactrlsub a\isactrlsub c\isactrlsub e\ oid\isactrlsub N\isactrlsub S\isactrlsub {\isadigit{1}}\ {\isasymlfloor}id\isactrlsub N\isactrlsub S\isactrlsub {\isadigit{1}}{\isasymrfloor}\ {\isasymlfloor}na\isactrlsub {\isadigit{5}}{\isasymrfloor}\ {\isasymlfloor}de\isactrlsub {\isadigit{5}}{\isasymrfloor}{\isachardoublequoteclose}}%
\SNIP{definition:namespace3-0}{%
\setisabellecontext{Brake{\isacharunderscore}{\kern0pt}System}%
\isakeywordONE{definition}\isamarkupfalse%
\ namespace\isactrlsub {\isadigit{3}}\ {\isacharcolon}{\kern0pt}{\isacharcolon}{\kern0pt}\ {\isachardoublequoteopen}{\isasymT}\isactrlsub N\isactrlsub a\isactrlsub m\isactrlsub e\isactrlsub s\isactrlsub p\isactrlsub a\isactrlsub c\isactrlsub e{\isachardoublequoteclose}\ \isakeywordTWO{where}\isanewline}%
\SNIP{definition:namespace3-1}{%
\ \ {\isachardoublequoteopen}namespace\isactrlsub {\isadigit{3}}\ {\isasymequiv}\ mk\isactrlsub N\isactrlsub a\isactrlsub m\isactrlsub e\isactrlsub s\isactrlsub p\isactrlsub a\isactrlsub c\isactrlsub e\ oid\isactrlsub N\isactrlsub S\isactrlsub {\isadigit{2}}\ {\isasymlfloor}id\isactrlsub N\isactrlsub S\isactrlsub {\isadigit{2}}{\isasymrfloor}\ {\isasymlfloor}na\isactrlsub {\isadigit{6}}{\isasymrfloor}\ {\isasymlfloor}de\isactrlsub {\isadigit{6}}{\isasymrfloor}{\isachardoublequoteclose}}%
\SNIP{definition:namespace4-0}{%
\setisabellecontext{Brake{\isacharunderscore}{\kern0pt}System}%
\isakeywordONE{definition}\isamarkupfalse%
\ namespace\isactrlsub {\isadigit{4}}\ {\isacharcolon}{\kern0pt}{\isacharcolon}{\kern0pt}\ {\isachardoublequoteopen}{\isasymT}\isactrlsub N\isactrlsub a\isactrlsub m\isactrlsub e\isactrlsub s\isactrlsub p\isactrlsub a\isactrlsub c\isactrlsub e{\isachardoublequoteclose}\ \isakeywordTWO{where}\isanewline}%
\SNIP{definition:namespace4-1}{%
\ \ {\isachardoublequoteopen}namespace\isactrlsub {\isadigit{4}}\ {\isasymequiv}\ mk\isactrlsub N\isactrlsub a\isactrlsub m\isactrlsub e\isactrlsub s\isactrlsub p\isactrlsub a\isactrlsub c\isactrlsub e\ oid\isactrlsub N\isactrlsub S\isactrlsub {\isadigit{3}}\ {\isasymlfloor}id\isactrlsub N\isactrlsub S\isactrlsub {\isadigit{3}}{\isasymrfloor}\ {\isasymlfloor}na\isactrlsub {\isadigit{7}}{\isasymrfloor}\ {\isasymlfloor}de\isactrlsub {\isadigit{7}}{\isasymrfloor}{\isachardoublequoteclose}}%
\SNIP{definition:brakecomponents-0}{%
\setisabellecontext{Brake{\isacharunderscore}{\kern0pt}System}%
\isakeywordONE{definition}\isamarkupfalse%
\ brakecomponents\ {\isacharcolon}{\kern0pt}{\isacharcolon}{\kern0pt}\ {\isachardoublequoteopen}{\isasymT}\isactrlsub B\isactrlsub r\isactrlsub a\isactrlsub k\isactrlsub e\isactrlsub C\isactrlsub o\isactrlsub m\isactrlsub p\isactrlsub o\isactrlsub n\isactrlsub e\isactrlsub n\isactrlsub t\ list{\isachardoublequoteclose}\ \isakeywordTWO{where}\isanewline}%
\SNIP{definition:brakecomponents-1}{%
\ \ {\isachardoublequoteopen}brakecomponents\ {\isasymequiv}\ {\isacharbrackleft}{\kern0pt}brakecomponent\isactrlsub {\isadigit{1}}{\isacharcomma}{\kern0pt}\ brakecomponent\isactrlsub {\isadigit{2}}{\isacharbrackright}{\kern0pt}{\isachardoublequoteclose}}%
\SNIP{definition:cad-models-0}{%
\setisabellecontext{Brake{\isacharunderscore}{\kern0pt}System}%
\isakeywordONE{definition}\isamarkupfalse%
\ cad{\isacharunderscore}{\kern0pt}models\ {\isacharcolon}{\kern0pt}{\isacharcolon}{\kern0pt}\ {\isachardoublequoteopen}{\isasymT}\isactrlsub C\isactrlsub A\isactrlsub D\isactrlsub {\isacharunderscore}{\kern0pt}\isactrlsub M\isactrlsub o\isactrlsub d\isactrlsub e\isactrlsub l\ list{\isachardoublequoteclose}\ \isakeywordTWO{where}\isanewline}%
\SNIP{definition:cad-models-1}{%
\ \ {\isachardoublequoteopen}cad{\isacharunderscore}{\kern0pt}models\ {\isasymequiv}\ {\isacharbrackleft}{\kern0pt}cad{\isacharunderscore}{\kern0pt}model\isactrlsub {\isadigit{1}}{\isacharcomma}{\kern0pt}\ cad{\isacharunderscore}{\kern0pt}model\isactrlsub {\isadigit{2}}{\isacharbrackright}{\kern0pt}{\isachardoublequoteclose}}%
\SNIP{definition:brakesystems-0}{%
\setisabellecontext{Brake{\isacharunderscore}{\kern0pt}System}%
\isakeywordONE{definition}\isamarkupfalse%
\ brakesystems\ {\isacharcolon}{\kern0pt}{\isacharcolon}{\kern0pt}\ {\isachardoublequoteopen}{\isasymT}\isactrlsub B\isactrlsub r\isactrlsub a\isactrlsub k\isactrlsub e\isactrlsub S\isactrlsub y\isactrlsub s\isactrlsub t\isactrlsub e\isactrlsub m\ list{\isachardoublequoteclose}\ \isakeywordTWO{where}\isanewline}%
\SNIP{definition:brakesystems-1}{%
\ \ {\isachardoublequoteopen}brakesystems\ {\isasymequiv}\ {\isacharbrackleft}{\kern0pt}brakesystem\isactrlsub {\isadigit{1}}{\isacharcomma}{\kern0pt}\ brakesystem\isactrlsub {\isadigit{2}}{\isacharbrackright}{\kern0pt}{\isachardoublequoteclose}}%
\SNIP{definition:string-parameters-0}{%
\setisabellecontext{Brake{\isacharunderscore}{\kern0pt}System}%
\isakeywordONE{definition}\isamarkupfalse%
\ string{\isacharunderscore}{\kern0pt}parameters\ {\isacharcolon}{\kern0pt}{\isacharcolon}{\kern0pt}\ {\isachardoublequoteopen}{\isasymT}\isactrlsub S\isactrlsub t\isactrlsub r\isactrlsub i\isactrlsub n\isactrlsub g\isactrlsub P\isactrlsub a\isactrlsub r\isactrlsub a\isactrlsub m\isactrlsub e\isactrlsub t\isactrlsub e\isactrlsub r\ list{\isachardoublequoteclose}\ \isakeywordTWO{where}\isanewline}%
\SNIP{definition:string-parameters-1}{%
\ \ {\isachardoublequoteopen}string{\isacharunderscore}{\kern0pt}parameters\ {\isasymequiv}\ {\isacharbrackleft}{\kern0pt}parameter\isactrlsub {\isadigit{1}}{\isacharcomma}{\kern0pt}\ parameter\isactrlsub {\isadigit{2}}{\isacharbrackright}{\kern0pt}{\isachardoublequoteclose}}%
\SNIP{definition:numeric-parameters-0}{%
\setisabellecontext{Brake{\isacharunderscore}{\kern0pt}System}%
\isakeywordONE{definition}\isamarkupfalse%
\ numeric{\isacharunderscore}{\kern0pt}parameters\ {\isacharcolon}{\kern0pt}{\isacharcolon}{\kern0pt}\ {\isachardoublequoteopen}{\isasymT}\isactrlsub N\isactrlsub u\isactrlsub m\isactrlsub e\isactrlsub r\isactrlsub i\isactrlsub c\isactrlsub P\isactrlsub a\isactrlsub r\isactrlsub a\isactrlsub m\isactrlsub e\isactrlsub t\isactrlsub e\isactrlsub r\ list{\isachardoublequoteclose}\ \isakeywordTWO{where}\isanewline}%
\SNIP{definition:numeric-parameters-1}{%
\ \ {\isachardoublequoteopen}numeric{\isacharunderscore}{\kern0pt}parameters\ {\isasymequiv}\ {\isacharbrackleft}{\kern0pt}parameter\isactrlsub {\isadigit{3}}{\isacharcomma}{\kern0pt}\ parameter\isactrlsub {\isadigit{4}}{\isacharbrackright}{\kern0pt}{\isachardoublequoteclose}}%
\SNIP{definition:namespaces-0}{%
\setisabellecontext{Brake{\isacharunderscore}{\kern0pt}System}%
\isakeywordONE{definition}\isamarkupfalse%
\ namespaces\ {\isacharcolon}{\kern0pt}{\isacharcolon}{\kern0pt}\ {\isachardoublequoteopen}{\isasymT}\isactrlsub N\isactrlsub a\isactrlsub m\isactrlsub e\isactrlsub s\isactrlsub p\isactrlsub a\isactrlsub c\isactrlsub e\ list{\isachardoublequoteclose}\ \isakeywordTWO{where}\isanewline}%
\SNIP{definition:namespaces-1}{%
\ \ {\isachardoublequoteopen}namespaces\ {\isasymequiv}\ {\isacharbrackleft}{\kern0pt}namespace\isactrlsub {\isadigit{1}}{\isacharcomma}{\kern0pt}\ namespace\isactrlsub {\isadigit{2}}{\isacharbrackright}{\kern0pt}{\isachardoublequoteclose}}%
\SNIP{definition:--0}{%
\setisabellecontext{Brake{\isacharunderscore}{\kern0pt}System}%
\isakeywordONE{definition}\isamarkupfalse%
\ {\isasymsigma}\ {\isacharcolon}{\kern0pt}{\isacharcolon}{\kern0pt}\ {\isachardoublequoteopen}{\isasymAA}\ state{\isachardoublequoteclose}\ \isakeywordTWO{where}\isanewline}%
\SNIP{definition:--1}{%
\ \ {\isachardoublequoteopen}{\isasymsigma}\ {\isasymequiv}\ {\isasymlparr}heap\ {\isacharequal}{\kern0pt}\ Map{\isachardot}{\kern0pt}empty{\isacharparenleft}{\kern0pt}oid\isactrlsub B\isactrlsub C\isactrlsub {\isadigit{0}}\ {\isasymmapsto}\ in\isactrlsub B\isactrlsub r\isactrlsub a\isactrlsub k\isactrlsub e\isactrlsub C\isactrlsub o\isactrlsub m\isactrlsub p\isactrlsub o\isactrlsub n\isactrlsub e\isactrlsub n\isactrlsub t\ brakecomponent\isactrlsub {\isadigit{1}}{\isacharcomma}{\kern0pt}\isanewline}%
\SNIP{definition:--2}{%
\ \ \ \ \ \ \ \ \ \ \ \ \ \ \ \ \ \ \ \ \ \ \ \ \ oid\isactrlsub B\isactrlsub C\isactrlsub {\isadigit{1}}\ {\isasymmapsto}\ in\isactrlsub B\isactrlsub r\isactrlsub a\isactrlsub k\isactrlsub e\isactrlsub C\isactrlsub o\isactrlsub m\isactrlsub p\isactrlsub o\isactrlsub n\isactrlsub e\isactrlsub n\isactrlsub t\ brakecomponent\isactrlsub {\isadigit{2}}{\isacharcomma}{\kern0pt}\isanewline}%
\SNIP{definition:--3}{%
\ \ \ \ \ \ \ \ \ \ \ \ \ \ \ \ \ \ \ \ \ \ \ \ \ oid\isactrlsub B\isactrlsub S\isactrlsub {\isadigit{0}}\ {\isasymmapsto}\ in\isactrlsub B\isactrlsub r\isactrlsub a\isactrlsub k\isactrlsub e\isactrlsub S\isactrlsub y\isactrlsub s\isactrlsub t\isactrlsub e\isactrlsub m\ brakesystem\isactrlsub {\isadigit{1}}{\isacharcomma}{\kern0pt}\isanewline}%
\SNIP{definition:--4}{%
\ \ \ \ \ \ \ \ \ \ \ \ \ \ \ \ \ \ \ \ \ \ \ \ \ oid\isactrlsub B\isactrlsub S\isactrlsub {\isadigit{1}}\ {\isasymmapsto}\ in\isactrlsub B\isactrlsub r\isactrlsub a\isactrlsub k\isactrlsub e\isactrlsub S\isactrlsub y\isactrlsub s\isactrlsub t\isactrlsub e\isactrlsub m\ brakesystem\isactrlsub {\isadigit{2}}{\isacharcomma}{\kern0pt}\isanewline}%
\SNIP{definition:--5}{%
\ \ \ \ \ \ \ \ \ \ \ \ \ \ \ \ \ \ \ \ \ \ \ \ \ oid\isactrlsub S\isactrlsub P\isactrlsub {\isadigit{0}}\ {\isasymmapsto}\ in\isactrlsub S\isactrlsub t\isactrlsub r\isactrlsub i\isactrlsub n\isactrlsub g\isactrlsub P\isactrlsub a\isactrlsub r\isactrlsub a\isactrlsub m\isactrlsub e\isactrlsub t\isactrlsub e\isactrlsub r\ parameter\isactrlsub {\isadigit{1}}{\isacharcomma}{\kern0pt}\isanewline}%
\SNIP{definition:--6}{%
\ \ \ \ \ \ \ \ \ \ \ \ \ \ \ \ \ \ \ \ \ \ \ \ \ oid\isactrlsub S\isactrlsub P\isactrlsub {\isadigit{1}}\ {\isasymmapsto}\ in\isactrlsub S\isactrlsub t\isactrlsub r\isactrlsub i\isactrlsub n\isactrlsub g\isactrlsub P\isactrlsub a\isactrlsub r\isactrlsub a\isactrlsub m\isactrlsub e\isactrlsub t\isactrlsub e\isactrlsub r\ parameter\isactrlsub {\isadigit{2}}{\isacharcomma}{\kern0pt}\isanewline}%
\SNIP{definition:--7}{%
\ \ \ \ \ \ \ \ \ \ \ \ \ \ \ \ \ \ \ \ \ \ \ \ \ oid\isactrlsub N\isactrlsub P\isactrlsub {\isadigit{0}}\ {\isasymmapsto}\ in\isactrlsub N\isactrlsub u\isactrlsub m\isactrlsub e\isactrlsub r\isactrlsub i\isactrlsub c\isactrlsub P\isactrlsub a\isactrlsub r\isactrlsub a\isactrlsub m\isactrlsub e\isactrlsub t\isactrlsub e\isactrlsub r\ parameter\isactrlsub {\isadigit{3}}{\isacharcomma}{\kern0pt}\isanewline}%
\SNIP{definition:--8}{%
\ \ \ \ \ \ \ \ \ \ \ \ \ \ \ \ \ \ \ \ \ \ \ \ \ oid\isactrlsub N\isactrlsub P\isactrlsub {\isadigit{1}}\ {\isasymmapsto}\ in\isactrlsub N\isactrlsub u\isactrlsub m\isactrlsub e\isactrlsub r\isactrlsub i\isactrlsub c\isactrlsub P\isactrlsub a\isactrlsub r\isactrlsub a\isactrlsub m\isactrlsub e\isactrlsub t\isactrlsub e\isactrlsub r\ parameter\isactrlsub {\isadigit{4}}{\isacharcomma}{\kern0pt}\isanewline}%
\SNIP{definition:--9}{%
\ \ \ \ \ \ \ \ \ \ \ \ \ \ \ \ \ \ \ \ \ \ \ \ \ oid\isactrlsub N\isactrlsub S\isactrlsub {\isadigit{0}}\ {\isasymmapsto}\ in\isactrlsub N\isactrlsub a\isactrlsub m\isactrlsub e\isactrlsub s\isactrlsub p\isactrlsub a\isactrlsub c\isactrlsub e\ namespace\isactrlsub {\isadigit{1}}{\isacharcomma}{\kern0pt}\isanewline}%
\SNIP{definition:--10}{%
\ \ \ \ \ \ \ \ \ \ \ \ \ \ \ \ \ \ \ \ \ \ \ \ \ oid\isactrlsub N\isactrlsub S\isactrlsub {\isadigit{1}}\ {\isasymmapsto}\ in\isactrlsub N\isactrlsub a\isactrlsub m\isactrlsub e\isactrlsub s\isactrlsub p\isactrlsub a\isactrlsub c\isactrlsub e\ namespace\isactrlsub {\isadigit{2}}{\isacharcomma}{\kern0pt}\isanewline}%
\SNIP{definition:--11}{%
\ \ \ \ \ \ \ \ \ \ \ \ \ \ \ \ \ \ \ \ \ \ \ \ \ oid\isactrlsub C\isactrlsub M\isactrlsub {\isadigit{0}}\ {\isasymmapsto}\ in\isactrlsub C\isactrlsub A\isactrlsub D\isactrlsub {\isacharunderscore}{\kern0pt}\isactrlsub M\isactrlsub o\isactrlsub d\isactrlsub e\isactrlsub l\ cad{\isacharunderscore}{\kern0pt}model\isactrlsub {\isadigit{1}}{\isacharcomma}{\kern0pt}\isanewline}%
\SNIP{definition:--12}{%
\ \ \ \ \ \ \ \ \ \ \ \ \ \ \ \ \ \ \ \ \ \ \ \ \ oid\isactrlsub C\isactrlsub M\isactrlsub {\isadigit{1}}\ {\isasymmapsto}\ in\isactrlsub C\isactrlsub A\isactrlsub D\isactrlsub {\isacharunderscore}{\kern0pt}\isactrlsub M\isactrlsub o\isactrlsub d\isactrlsub e\isactrlsub l\ cad{\isacharunderscore}{\kern0pt}model\isactrlsub {\isadigit{2}}{\isacharparenright}{\kern0pt}{\isacharcomma}{\kern0pt}\isanewline}%
\SNIP{definition:--13}{%
\ \ \ \ \ \ \ \ assocs\ {\isacharequal}{\kern0pt}\ Map{\isachardot}{\kern0pt}empty{\isacharparenleft}{\kern0pt}oid\isactrlsub N\isactrlsub a\isactrlsub m\isactrlsub e\isactrlsub s\isactrlsub p\isactrlsub a\isactrlsub c\isactrlsub e{\isasymP}{\isasymA}{\isasymR}{\isasymA}{\isasymM}{\isasymE}{\isasymT}{\isasymE}{\isasymR}{\isasymS}\ {\isasymmapsto}\isanewline}%
\SNIP{definition:--14}{%
\ \ \ \ \ \ \ \ \ \ \ \ \ \ \ \ \ \ \ \ \ \ \ \ \ \ \ \ \ \ {\isacharbrackleft}{\kern0pt}{\isacharbrackleft}{\kern0pt}{\isacharbrackleft}{\kern0pt}oid\isactrlsub N\isactrlsub S\isactrlsub {\isadigit{0}}{\isacharbrackright}{\kern0pt}{\isacharcomma}{\kern0pt}{\isacharbrackleft}{\kern0pt}oid\isactrlsub S\isactrlsub P\isactrlsub {\isadigit{0}}{\isacharbrackright}{\kern0pt}{\isacharbrackright}{\kern0pt}{\isacharcomma}{\kern0pt}{\isacharbrackleft}{\kern0pt}{\isacharbrackleft}{\kern0pt}oid\isactrlsub N\isactrlsub S\isactrlsub {\isadigit{1}}{\isacharbrackright}{\kern0pt}{\isacharcomma}{\kern0pt}{\isacharbrackleft}{\kern0pt}oid\isactrlsub S\isactrlsub P\isactrlsub {\isadigit{1}}{\isacharbrackright}{\kern0pt}{\isacharbrackright}{\kern0pt}{\isacharbrackright}{\kern0pt}{\isacharcomma}{\kern0pt}\isanewline}%
\SNIP{definition:--15}{%
\ \ \ \ \ \ \ \ \ \ \ \ \ \ \ \ \ \ \ \ \ \ \ \ \ \ \ oid\isactrlsub C\isactrlsub A\isactrlsub D\isactrlsub {\isacharunderscore}{\kern0pt}\isactrlsub M\isactrlsub o\isactrlsub d\isactrlsub e\isactrlsub l{\isasymN}{\isasymA}{\isasymM}{\isasymE}{\isasymS}{\isasymP}{\isasymA}{\isasymC}{\isasymE}{\isasymS}\ {\isasymmapsto}\isanewline}%
\SNIP{definition:--16}{%
\ \ \ \ \ \ \ \ \ \ \ \ \ \ \ \ \ \ \ \ \ \ \ \ \ \ \ \ \ \ {\isacharbrackleft}{\kern0pt}{\isacharbrackleft}{\kern0pt}{\isacharbrackleft}{\kern0pt}oid\isactrlsub C\isactrlsub M\isactrlsub {\isadigit{0}}{\isacharbrackright}{\kern0pt}{\isacharcomma}{\kern0pt}{\isacharbrackleft}{\kern0pt}oid\isactrlsub N\isactrlsub S\isactrlsub {\isadigit{0}}{\isacharbrackright}{\kern0pt}{\isacharbrackright}{\kern0pt}{\isacharcomma}{\kern0pt}{\isacharbrackleft}{\kern0pt}{\isacharbrackleft}{\kern0pt}oid\isactrlsub C\isactrlsub M\isactrlsub {\isadigit{1}}{\isacharbrackright}{\kern0pt}{\isacharcomma}{\kern0pt}{\isacharbrackleft}{\kern0pt}oid\isactrlsub N\isactrlsub S\isactrlsub {\isadigit{1}}{\isacharbrackright}{\kern0pt}{\isacharbrackright}{\kern0pt}{\isacharbrackright}{\kern0pt}{\isacharcomma}{\kern0pt}\isanewline}%
\SNIP{definition:--17}{%
\ \ \ \ \ \ \ \ \ \ \ \ \ \ \ \ \ \ \ \ \ \ \ \ \ \ \ oid\isactrlsub B\isactrlsub r\isactrlsub a\isactrlsub k\isactrlsub e\isactrlsub S\isactrlsub y\isactrlsub s\isactrlsub t\isactrlsub e\isactrlsub m{\isasymB}{\isasymR}{\isasymA}{\isasymK}{\isasymE}{\isasymC}{\isasymO}{\isasymM}{\isasymP}{\isasymO}{\isasymN}{\isasymE}{\isasymN}{\isasymT}{\isasymS}\ {\isasymmapsto}\isanewline}%
\SNIP{definition:--18}{%
\ \ \ \ \ \ \ \ \ \ \ \ \ \ \ \ \ \ \ \ \ \ \ \ \ \ \ \ \ \ {\isacharbrackleft}{\kern0pt}{\isacharbrackleft}{\kern0pt}{\isacharbrackleft}{\kern0pt}oid\isactrlsub B\isactrlsub S\isactrlsub {\isadigit{0}}{\isacharbrackright}{\kern0pt}{\isacharcomma}{\kern0pt}{\isacharbrackleft}{\kern0pt}oid\isactrlsub B\isactrlsub C\isactrlsub {\isadigit{0}}{\isacharbrackright}{\kern0pt}{\isacharbrackright}{\kern0pt}{\isacharcomma}{\kern0pt}{\isacharbrackleft}{\kern0pt}{\isacharbrackleft}{\kern0pt}oid\isactrlsub B\isactrlsub S\isactrlsub {\isadigit{1}}{\isacharbrackright}{\kern0pt}{\isacharcomma}{\kern0pt}{\isacharbrackleft}{\kern0pt}oid\isactrlsub B\isactrlsub C\isactrlsub {\isadigit{1}}{\isacharbrackright}{\kern0pt}{\isacharbrackright}{\kern0pt}{\isacharbrackright}{\kern0pt}{\isacharparenright}{\kern0pt}{\isasymrparr}{\isachardoublequoteclose}}%
\SNIP{abbreviation:4aac68-0}{%
\setisabellecontext{Brake{\isacharunderscore}{\kern0pt}System}%
\isakeywordONE{abbreviation}\isamarkupfalse%
\ {\isachardoublequoteopen}{\isasymtau}\ {\isasymequiv}\ {\isacharparenleft}{\kern0pt}{\isasymsigma}{\isacharcomma}{\kern0pt}\ {\isasymsigma}{\isacharparenright}{\kern0pt}{\isachardoublequoteclose}}%
\SNIP{text:1fcb30-0}{%
\setisabellecontext{Brake{\isacharunderscore}{\kern0pt}System}%
There is already an equivalent definition of {\isasymtau}\isactrlsub {\isadigit{0}}\ {\isasymequiv}\ {\isacharparenleft}{\kern0pt}{\isasymsigma}\isactrlsub {\isadigit{0}}{\isacharcomma}{\kern0pt}\ {\isasymsigma}\isactrlsub {\isadigit{0}}{\isacharparenright}{\kern0pt} in
  Featherweight{\isacharunderscore}{\kern0pt}OCL{\isachardot}{\kern0pt}UML{\isacharunderscore}{\kern0pt}State.\isamarkuptrue%
}%
\SNIP{lemma:-0-equiv-0}{%
\setisabellecontext{Brake{\isacharunderscore}{\kern0pt}System}%
\isakeywordONE{lemma}\isamarkupfalse%
\ {\isasymtau}\isactrlsub {\isadigit{0}}{\isacharunderscore}{\kern0pt}equiv{\isacharcolon}{\kern0pt}\ {\isachardoublequoteopen}{\isasymtau}\isactrlsub {\isadigit{0}}\ {\isasymequiv}\ {\isacharparenleft}{\kern0pt}{\isasymsigma}\isactrlsub {\isadigit{0}}{\isacharcomma}{\kern0pt}\ {\isasymsigma}\isactrlsub {\isadigit{0}}{\isacharparenright}{\kern0pt}{\isachardoublequoteclose}\isadelimproof
\endisadelimproof
\isanewline}%
\SNIP{lemma:-0-equiv-1}{%
\isadelimproof
\ \ \endisadelimproof
\isatagproof
\isakeywordONE{unfolding}\isamarkupfalse%
\ {\isasymsigma}\isactrlsub {\isadigit{0}}{\isacharunderscore}{\kern0pt}def\ {\isasymtau}\isactrlsub {\isadigit{0}}{\isacharunderscore}{\kern0pt}def%
\endisatagproof
\isanewline}%
\SNIP{lemma:-0-equiv-2}{%
\isatagproof
\ \ \isakeywordONE{by}\isamarkupfalse%
\ argo\endisatagproof
\isadelimproof
\endisadelimproof
}%
\SNIP{lemma:refl0---wff-0}{%
\setisabellecontext{Brake{\isacharunderscore}{\kern0pt}System}%
\isakeywordONE{lemma}\isamarkupfalse%
\ refl\isactrlsub {\isadigit{0}}{\isacharunderscore}{\kern0pt}{\isasymtau}{\isacharunderscore}{\kern0pt}wff{\isacharcolon}{\kern0pt}\ {\isachardoublequoteopen}WFF\ {\isasymtau}\isactrlsub {\isadigit{0}}{\isachardoublequoteclose}\isadelimproof
\endisadelimproof
\isanewline}%
\SNIP{lemma:refl0---wff-1}{%
\isadelimproof
\ \ \endisadelimproof
\isatagproof
\isakeywordONE{by}\isamarkupfalse%
{\isacharparenleft}{\kern0pt}auto\ simp{\isacharcolon}{\kern0pt}\ WFF{\isacharunderscore}{\kern0pt}def\ {\isasymtau}\isactrlsub {\isadigit{0}}{\isacharunderscore}{\kern0pt}equiv\ {\isasymtau}\isactrlsub {\isadigit{0}}{\isacharunderscore}{\kern0pt}def{\isacharparenright}{\kern0pt}\endisatagproof
\isadelimproof
\endisadelimproof
}%
\SNIP{lemma:refl---wff-0}{%
\setisabellecontext{Brake{\isacharunderscore}{\kern0pt}System}%
\isakeywordONE{lemma}\isamarkupfalse%
\ refl{\isacharunderscore}{\kern0pt}{\isasymtau}{\isacharunderscore}{\kern0pt}wff{\isacharcolon}{\kern0pt}\ {\isachardoublequoteopen}WFF\ {\isasymtau}{\isachardoublequoteclose}\isadelimproof
\endisadelimproof
\isanewline}%
\SNIP{lemma:refl---wff-1}{%
\isadelimproof
\ \ \endisadelimproof
\isatagproof
\isakeywordONE{by}\isamarkupfalse%
{\isacharparenleft}{\kern0pt}auto\ simp{\isacharcolon}{\kern0pt}\ WFF{\isacharunderscore}{\kern0pt}def\ {\isasymsigma}{\isacharunderscore}{\kern0pt}def\ oid\isactrlsub B\isactrlsub C\isactrlsub {\isadigit{0}}{\isacharunderscore}{\kern0pt}def\ oid\isactrlsub B\isactrlsub C\isactrlsub {\isadigit{1}}{\isacharunderscore}{\kern0pt}def\ oid\isactrlsub B\isactrlsub S\isactrlsub {\isadigit{0}}{\isacharunderscore}{\kern0pt}def\ oid\isactrlsub B\isactrlsub S\isactrlsub {\isadigit{1}}{\isacharunderscore}{\kern0pt}def%
\endisatagproof
\isanewline}%
\SNIP{lemma:refl---wff-2}{%
\isatagproof
\ \ \ \ \ \ \ \ \ \ \ \ \ \ \ \ oid\isactrlsub S\isactrlsub P\isactrlsub {\isadigit{0}}{\isacharunderscore}{\kern0pt}def\ oid\isactrlsub S\isactrlsub P\isactrlsub {\isadigit{1}}{\isacharunderscore}{\kern0pt}def\ oid\isactrlsub N\isactrlsub P\isactrlsub {\isadigit{0}}{\isacharunderscore}{\kern0pt}def\ oid\isactrlsub N\isactrlsub P\isactrlsub {\isadigit{1}}{\isacharunderscore}{\kern0pt}def\ oid\isactrlsub N\isactrlsub S\isactrlsub {\isadigit{0}}{\isacharunderscore}{\kern0pt}def\ oid\isactrlsub N\isactrlsub S\isactrlsub {\isadigit{1}}{\isacharunderscore}{\kern0pt}def%
\endisatagproof
\isanewline}%
\SNIP{lemma:refl---wff-3}{%
\isatagproof
\ \ \ \ \ \ \ \ \ \ \ \ \ \ \ \ oid\isactrlsub C\isactrlsub M\isactrlsub {\isadigit{0}}{\isacharunderscore}{\kern0pt}def\ oid\isactrlsub C\isactrlsub M\isactrlsub {\isadigit{1}}{\isacharunderscore}{\kern0pt}def\ oid\isactrlsub {\isasymAA}\ brakecomponent\isactrlsub {\isadigit{1}}{\isacharunderscore}{\kern0pt}def\ brakecomponent\isactrlsub {\isadigit{2}}{\isacharunderscore}{\kern0pt}def%
\endisatagproof
\isanewline}%
\SNIP{lemma:refl---wff-4}{%
\isatagproof
\ \ \ \ \ \ \ \ \ \ \ \ \ \ \ \ cad{\isacharunderscore}{\kern0pt}model\isactrlsub {\isadigit{1}}{\isacharunderscore}{\kern0pt}def\ cad{\isacharunderscore}{\kern0pt}model\isactrlsub {\isadigit{2}}{\isacharunderscore}{\kern0pt}def\ brakesystem\isactrlsub {\isadigit{1}}{\isacharunderscore}{\kern0pt}def\ brakesystem\isactrlsub {\isadigit{2}}{\isacharunderscore}{\kern0pt}def%
\endisatagproof
\isanewline}%
\SNIP{lemma:refl---wff-5}{%
\isatagproof
\ \ \ \ \ \ \ \ \ \ \ \ \ \ \ \ parameter\isactrlsub {\isadigit{1}}{\isacharunderscore}{\kern0pt}def\ parameter\isactrlsub {\isadigit{2}}{\isacharunderscore}{\kern0pt}def\ parameter\isactrlsub {\isadigit{3}}{\isacharunderscore}{\kern0pt}def\ parameter\isactrlsub {\isadigit{4}}{\isacharunderscore}{\kern0pt}def%
\endisatagproof
\isanewline}%
\SNIP{lemma:refl---wff-6}{%
\isatagproof
\ \ \ \ \ \ \ \ \ \ \ \ \ \ \ \ namespace\isactrlsub {\isadigit{1}}{\isacharunderscore}{\kern0pt}def\ namespace\isactrlsub {\isadigit{2}}{\isacharunderscore}{\kern0pt}def{\isacharparenright}{\kern0pt}\endisatagproof
\isadelimproof
\endisadelimproof
}%
\SNIP{lemma:basic---wff-0}{%
\setisabellecontext{Brake{\isacharunderscore}{\kern0pt}System}%
\isakeywordONE{lemma}\isamarkupfalse%
\ basic{\isacharunderscore}{\kern0pt}{\isasymtau}{\isacharunderscore}{\kern0pt}wff{\isacharcolon}{\kern0pt}\ {\isachardoublequoteopen}WFF\ {\isacharparenleft}{\kern0pt}{\isasymsigma}\isactrlsub {\isadigit{0}}{\isacharcomma}{\kern0pt}\ {\isasymsigma}{\isacharparenright}{\kern0pt}{\isachardoublequoteclose}\isadelimproof
\endisadelimproof
\isanewline}%
\SNIP{lemma:basic---wff-1}{%
\isadelimproof
\ \ \endisadelimproof
\isatagproof
\isakeywordONE{by}\isamarkupfalse%
{\isacharparenleft}{\kern0pt}auto\ simp{\isacharcolon}{\kern0pt}\ WFF{\isacharunderscore}{\kern0pt}def\ {\isasymsigma}\isactrlsub {\isadigit{0}}{\isacharunderscore}{\kern0pt}def\ {\isasymsigma}{\isacharunderscore}{\kern0pt}def\ oid\isactrlsub B\isactrlsub C\isactrlsub {\isadigit{0}}{\isacharunderscore}{\kern0pt}def\ oid\isactrlsub B\isactrlsub C\isactrlsub {\isadigit{1}}{\isacharunderscore}{\kern0pt}def\ oid\isactrlsub B\isactrlsub S\isactrlsub {\isadigit{0}}{\isacharunderscore}{\kern0pt}def\ oid\isactrlsub B\isactrlsub S\isactrlsub {\isadigit{1}}{\isacharunderscore}{\kern0pt}def%
\endisatagproof
\isanewline}%
\SNIP{lemma:basic---wff-2}{%
\isatagproof
\ \ \ \ \ \ \ \ \ \ \ \ \ \ \ \ oid\isactrlsub S\isactrlsub P\isactrlsub {\isadigit{0}}{\isacharunderscore}{\kern0pt}def\ oid\isactrlsub S\isactrlsub P\isactrlsub {\isadigit{1}}{\isacharunderscore}{\kern0pt}def\ oid\isactrlsub N\isactrlsub P\isactrlsub {\isadigit{0}}{\isacharunderscore}{\kern0pt}def\ oid\isactrlsub N\isactrlsub P\isactrlsub {\isadigit{1}}{\isacharunderscore}{\kern0pt}def\ oid\isactrlsub N\isactrlsub S\isactrlsub {\isadigit{0}}{\isacharunderscore}{\kern0pt}def\ oid\isactrlsub N\isactrlsub S\isactrlsub {\isadigit{1}}{\isacharunderscore}{\kern0pt}def%
\endisatagproof
\isanewline}%
\SNIP{lemma:basic---wff-3}{%
\isatagproof
\ \ \ \ \ \ \ \ \ \ \ \ \ \ \ \ oid\isactrlsub C\isactrlsub M\isactrlsub {\isadigit{0}}{\isacharunderscore}{\kern0pt}def\ oid\isactrlsub C\isactrlsub M\isactrlsub {\isadigit{1}}{\isacharunderscore}{\kern0pt}def\ oid\isactrlsub {\isasymAA}\ brakecomponent\isactrlsub {\isadigit{1}}{\isacharunderscore}{\kern0pt}def\ brakecomponent\isactrlsub {\isadigit{2}}{\isacharunderscore}{\kern0pt}def%
\endisatagproof
\isanewline}%
\SNIP{lemma:basic---wff-4}{%
\isatagproof
\ \ \ \ \ \ \ \ \ \ \ \ \ \ \ \ cad{\isacharunderscore}{\kern0pt}model\isactrlsub {\isadigit{1}}{\isacharunderscore}{\kern0pt}def\ cad{\isacharunderscore}{\kern0pt}model\isactrlsub {\isadigit{2}}{\isacharunderscore}{\kern0pt}def\ brakesystem\isactrlsub {\isadigit{1}}{\isacharunderscore}{\kern0pt}def\ brakesystem\isactrlsub {\isadigit{2}}{\isacharunderscore}{\kern0pt}def%
\endisatagproof
\isanewline}%
\SNIP{lemma:basic---wff-5}{%
\isatagproof
\ \ \ \ \ \ \ \ \ \ \ \ \ \ \ \ parameter\isactrlsub {\isadigit{1}}{\isacharunderscore}{\kern0pt}def\ parameter\isactrlsub {\isadigit{2}}{\isacharunderscore}{\kern0pt}def\ parameter\isactrlsub {\isadigit{3}}{\isacharunderscore}{\kern0pt}def\ parameter\isactrlsub {\isadigit{4}}{\isacharunderscore}{\kern0pt}def%
\endisatagproof
\isanewline}%
\SNIP{lemma:basic---wff-6}{%
\isatagproof
\ \ \ \ \ \ \ \ \ \ \ \ \ \ \ \ namespace\isactrlsub {\isadigit{1}}{\isacharunderscore}{\kern0pt}def\ namespace\isactrlsub {\isadigit{2}}{\isacharunderscore}{\kern0pt}def{\isacharparenright}{\kern0pt}\endisatagproof
\isadelimproof
\endisadelimproof
}%
\SNIP{lemma:--0}{%
\setisabellecontext{Brake{\isacharunderscore}{\kern0pt}System}%
\isakeywordONE{lemma}\isamarkupfalse%
{\isacharbrackleft}{\kern0pt}simp{\isacharcomma}{\kern0pt}\ code{\isacharunderscore}{\kern0pt}unfold{\isacharbrackright}{\kern0pt}{\isacharcolon}{\kern0pt}\ {\isachardoublequoteopen}dom\ {\isacharparenleft}{\kern0pt}heap\ {\isasymsigma}{\isacharparenright}{\kern0pt}\ {\isacharequal}{\kern0pt}\ {\isacharbraceleft}{\kern0pt}oid\isactrlsub B\isactrlsub C\isactrlsub {\isadigit{0}}{\isacharcomma}{\kern0pt}\ oid\isactrlsub B\isactrlsub C\isactrlsub {\isadigit{1}}{\isacharcomma}{\kern0pt}\ oid\isactrlsub B\isactrlsub S\isactrlsub {\isadigit{0}}{\isacharcomma}{\kern0pt}\ oid\isactrlsub B\isactrlsub S\isactrlsub {\isadigit{1}}{\isacharcomma}{\kern0pt}\isanewline}%
\SNIP{lemma:--1}{%
\ \ \ \ \ \ \ \ \ \ \ \ \ \ \ \ \ \ \ \ \ \ \ \ \ \ \ \ \ \ \ \ \ \ \ \ \ \ \ \ \ \ \ \ oid\isactrlsub S\isactrlsub P\isactrlsub {\isadigit{0}}{\isacharcomma}{\kern0pt}\ oid\isactrlsub S\isactrlsub P\isactrlsub {\isadigit{1}}{\isacharcomma}{\kern0pt}\ oid\isactrlsub N\isactrlsub P\isactrlsub {\isadigit{0}}{\isacharcomma}{\kern0pt}\ oid\isactrlsub N\isactrlsub P\isactrlsub {\isadigit{1}}{\isacharcomma}{\kern0pt}\isanewline}%
\SNIP{lemma:--2}{%
\ \ \ \ \ \ \ \ \ \ \ \ \ \ \ \ \ \ \ \ \ \ \ \ \ \ \ \ \ \ \ \ \ \ \ \ \ \ \ \ \ \ \ \ oid\isactrlsub N\isactrlsub S\isactrlsub {\isadigit{0}}{\isacharcomma}{\kern0pt}\ oid\isactrlsub N\isactrlsub S\isactrlsub {\isadigit{1}}{\isacharcomma}{\kern0pt}\ oid\isactrlsub C\isactrlsub M\isactrlsub {\isadigit{0}}{\isacharcomma}{\kern0pt}\ oid\isactrlsub C\isactrlsub M\isactrlsub {\isadigit{1}}{\isacharbraceright}{\kern0pt}{\isachardoublequoteclose}\isadelimproof
\endisadelimproof
\isanewline}%
\SNIP{lemma:--3}{%
\isadelimproof
\ \ \endisadelimproof
\isatagproof
\isakeywordONE{unfolding}\isamarkupfalse%
\ {\isasymsigma}{\isacharunderscore}{\kern0pt}def%
\endisatagproof
\isanewline}%
\SNIP{lemma:--4}{%
\isatagproof
\ \ \isakeywordONE{by}\isamarkupfalse%
\ auto\endisatagproof
\isadelimproof
\endisadelimproof
}%
\SNIP{lemma:--0}{%
\setisabellecontext{Brake{\isacharunderscore}{\kern0pt}System}%
\isakeywordONE{lemma}\isamarkupfalse%
{\isacharbrackleft}{\kern0pt}simp{\isacharcomma}{\kern0pt}\ code{\isacharunderscore}{\kern0pt}unfold{\isacharbrackright}{\kern0pt}{\isacharcolon}{\kern0pt}\ {\isachardoublequoteopen}dom\ {\isacharparenleft}{\kern0pt}heap\ {\isasymsigma}\isactrlsub {\isadigit{0}}{\isacharparenright}{\kern0pt}\ {\isacharequal}{\kern0pt}\ {\isacharbraceleft}{\kern0pt}{\isacharbraceright}{\kern0pt}{\isachardoublequoteclose}\isadelimproof
\endisadelimproof
\isanewline}%
\SNIP{lemma:--1}{%
\isadelimproof
\ \ \endisadelimproof
\isatagproof
\isakeywordONE{unfolding}\isamarkupfalse%
\ {\isasymsigma}\isactrlsub {\isadigit{0}}{\isacharunderscore}{\kern0pt}def%
\endisatagproof
\isanewline}%
\SNIP{lemma:--2}{%
\isatagproof
\ \ \isakeywordONE{by}\isamarkupfalse%
\ auto\endisatagproof
\isadelimproof
\endisadelimproof
}%
\SNIP{lemma:--0}{%
\setisabellecontext{Brake{\isacharunderscore}{\kern0pt}System}%
\isakeywordONE{lemma}\isamarkupfalse%
{\isacharbrackleft}{\kern0pt}code{\isacharunderscore}{\kern0pt}unfold{\isacharbrackright}{\kern0pt}{\isacharcolon}{\kern0pt}\ {\isachardoublequoteopen}ran\ {\isacharparenleft}{\kern0pt}heap\ {\isasymsigma}{\isacharparenright}{\kern0pt}\ {\isacharequal}{\kern0pt}\ {\isacharbraceleft}{\kern0pt}\isanewline}%
\SNIP{lemma:--1}{%
\ \ in\isactrlsub B\isactrlsub r\isactrlsub a\isactrlsub k\isactrlsub e\isactrlsub C\isactrlsub o\isactrlsub m\isactrlsub p\isactrlsub o\isactrlsub n\isactrlsub e\isactrlsub n\isactrlsub t\ brakecomponent\isactrlsub {\isadigit{1}}{\isacharcomma}{\kern0pt}\ in\isactrlsub B\isactrlsub r\isactrlsub a\isactrlsub k\isactrlsub e\isactrlsub C\isactrlsub o\isactrlsub m\isactrlsub p\isactrlsub o\isactrlsub n\isactrlsub e\isactrlsub n\isactrlsub t\ brakecomponent\isactrlsub {\isadigit{2}}{\isacharcomma}{\kern0pt}\isanewline}%
\SNIP{lemma:--2}{%
\ \ in\isactrlsub B\isactrlsub r\isactrlsub a\isactrlsub k\isactrlsub e\isactrlsub S\isactrlsub y\isactrlsub s\isactrlsub t\isactrlsub e\isactrlsub m\ brakesystem\isactrlsub {\isadigit{1}}{\isacharcomma}{\kern0pt}\ in\isactrlsub B\isactrlsub r\isactrlsub a\isactrlsub k\isactrlsub e\isactrlsub S\isactrlsub y\isactrlsub s\isactrlsub t\isactrlsub e\isactrlsub m\ brakesystem\isactrlsub {\isadigit{2}}{\isacharcomma}{\kern0pt}\isanewline}%
\SNIP{lemma:--3}{%
\ \ in\isactrlsub S\isactrlsub t\isactrlsub r\isactrlsub i\isactrlsub n\isactrlsub g\isactrlsub P\isactrlsub a\isactrlsub r\isactrlsub a\isactrlsub m\isactrlsub e\isactrlsub t\isactrlsub e\isactrlsub r\ parameter\isactrlsub {\isadigit{1}}{\isacharcomma}{\kern0pt}\ in\isactrlsub S\isactrlsub t\isactrlsub r\isactrlsub i\isactrlsub n\isactrlsub g\isactrlsub P\isactrlsub a\isactrlsub r\isactrlsub a\isactrlsub m\isactrlsub e\isactrlsub t\isactrlsub e\isactrlsub r\ parameter\isactrlsub {\isadigit{2}}{\isacharcomma}{\kern0pt}\isanewline}%
\SNIP{lemma:--4}{%
\ \ in\isactrlsub N\isactrlsub u\isactrlsub m\isactrlsub e\isactrlsub r\isactrlsub i\isactrlsub c\isactrlsub P\isactrlsub a\isactrlsub r\isactrlsub a\isactrlsub m\isactrlsub e\isactrlsub t\isactrlsub e\isactrlsub r\ parameter\isactrlsub {\isadigit{3}}{\isacharcomma}{\kern0pt}\ in\isactrlsub N\isactrlsub u\isactrlsub m\isactrlsub e\isactrlsub r\isactrlsub i\isactrlsub c\isactrlsub P\isactrlsub a\isactrlsub r\isactrlsub a\isactrlsub m\isactrlsub e\isactrlsub t\isactrlsub e\isactrlsub r\ parameter\isactrlsub {\isadigit{4}}{\isacharcomma}{\kern0pt}\isanewline}%
\SNIP{lemma:--5}{%
\ \ in\isactrlsub N\isactrlsub a\isactrlsub m\isactrlsub e\isactrlsub s\isactrlsub p\isactrlsub a\isactrlsub c\isactrlsub e\ namespace\isactrlsub {\isadigit{1}}{\isacharcomma}{\kern0pt}\ in\isactrlsub N\isactrlsub a\isactrlsub m\isactrlsub e\isactrlsub s\isactrlsub p\isactrlsub a\isactrlsub c\isactrlsub e\ namespace\isactrlsub {\isadigit{2}}{\isacharcomma}{\kern0pt}\isanewline}%
\SNIP{lemma:--6}{%
\ \ in\isactrlsub C\isactrlsub A\isactrlsub D\isactrlsub {\isacharunderscore}{\kern0pt}\isactrlsub M\isactrlsub o\isactrlsub d\isactrlsub e\isactrlsub l\ cad{\isacharunderscore}{\kern0pt}model\isactrlsub {\isadigit{1}}{\isacharcomma}{\kern0pt}\ in\isactrlsub C\isactrlsub A\isactrlsub D\isactrlsub {\isacharunderscore}{\kern0pt}\isactrlsub M\isactrlsub o\isactrlsub d\isactrlsub e\isactrlsub l\ cad{\isacharunderscore}{\kern0pt}model\isactrlsub {\isadigit{2}}{\isacharbraceright}{\kern0pt}{\isachardoublequoteclose}\isadelimproof
\endisadelimproof
\isanewline}%
\SNIP{lemma:--7}{%
\isadelimproof
\ \ \endisadelimproof
\isatagproof
\isakeywordONE{unfolding}\isamarkupfalse%
\ {\isasymsigma}{\isacharunderscore}{\kern0pt}def\ oid\isactrlsub B\isactrlsub C\isactrlsub {\isadigit{0}}{\isacharunderscore}{\kern0pt}def\ oid\isactrlsub B\isactrlsub C\isactrlsub {\isadigit{1}}{\isacharunderscore}{\kern0pt}def%
\endisatagproof
\isanewline}%
\SNIP{lemma:--8}{%
\isatagproof
\ \ \ \ \ \ \ \ \ \ \ \ oid\isactrlsub B\isactrlsub S\isactrlsub {\isadigit{0}}{\isacharunderscore}{\kern0pt}def\ oid\isactrlsub B\isactrlsub S\isactrlsub {\isadigit{1}}{\isacharunderscore}{\kern0pt}def\ oid\isactrlsub S\isactrlsub P\isactrlsub {\isadigit{0}}{\isacharunderscore}{\kern0pt}def\ oid\isactrlsub S\isactrlsub P\isactrlsub {\isadigit{1}}{\isacharunderscore}{\kern0pt}def%
\endisatagproof
\isanewline}%
\SNIP{lemma:--9}{%
\isatagproof
\ \ \ \ \ \ \ \ \ \ \ \ oid\isactrlsub N\isactrlsub P\isactrlsub {\isadigit{0}}{\isacharunderscore}{\kern0pt}def\ oid\isactrlsub N\isactrlsub P\isactrlsub {\isadigit{1}}{\isacharunderscore}{\kern0pt}def\ oid\isactrlsub N\isactrlsub S\isactrlsub {\isadigit{0}}{\isacharunderscore}{\kern0pt}def\ oid\isactrlsub N\isactrlsub S\isactrlsub {\isadigit{1}}{\isacharunderscore}{\kern0pt}def%
\endisatagproof
\isanewline}%
\SNIP{lemma:--10}{%
\isatagproof
\ \ \ \ \ \ \ \ \ \ \ \ oid\isactrlsub C\isactrlsub M\isactrlsub {\isadigit{0}}{\isacharunderscore}{\kern0pt}def\ oid\isactrlsub C\isactrlsub M\isactrlsub {\isadigit{1}}{\isacharunderscore}{\kern0pt}def%
\endisatagproof
\isanewline}%
\SNIP{lemma:--11}{%
\isatagproof
\ \ \isakeywordONE{by}\isamarkupfalse%
\ {\isacharparenleft}{\kern0pt}simp\ add{\isacharcolon}{\kern0pt}\ insert{\isacharunderscore}{\kern0pt}commute{\isacharparenright}{\kern0pt}\endisatagproof
\isadelimproof
\endisadelimproof
}%
\SNIP{lemma:--0}{%
\setisabellecontext{Brake{\isacharunderscore}{\kern0pt}System}%
\isakeywordONE{lemma}\isamarkupfalse%
{\isacharbrackleft}{\kern0pt}code{\isacharunderscore}{\kern0pt}unfold{\isacharbrackright}{\kern0pt}{\isacharcolon}{\kern0pt}\ {\isachardoublequoteopen}ran\ {\isacharparenleft}{\kern0pt}heap\ {\isasymsigma}\isactrlsub {\isadigit{0}}{\isacharparenright}{\kern0pt}\ {\isacharequal}{\kern0pt}\ {\isacharbraceleft}{\kern0pt}{\isacharbraceright}{\kern0pt}{\isachardoublequoteclose}\isadelimproof
\endisadelimproof
\isanewline}%
\SNIP{lemma:--1}{%
\isadelimproof
\ \ \endisadelimproof
\isatagproof
\isakeywordONE{unfolding}\isamarkupfalse%
\ {\isasymsigma}\isactrlsub {\isadigit{0}}{\isacharunderscore}{\kern0pt}def%
\endisatagproof
\isanewline}%
\SNIP{lemma:--2}{%
\isatagproof
\ \ \isakeywordONE{by}\isamarkupfalse%
\ simp\endisatagproof
\isadelimproof
\endisadelimproof
}%
\SNIP{subsection:f0cb2a-0}{%
\setisabellecontext{Brake{\isacharunderscore}{\kern0pt}System}%
\isadelimdocument
\endisadelimdocument
\isatagdocument
Abbreviations for Constant OCL Values\isamarkuptrue%
\endisatagdocument
\isadelimdocument
\endisadelimdocument
}%
\SNIP{definition:xbrakecomponent-1-0}{%
\setisabellecontext{Brake{\isacharunderscore}{\kern0pt}System}%
\isakeywordONE{definition}\isamarkupfalse%
\ x\isactrlsub b\isactrlsub r\isactrlsub a\isactrlsub k\isactrlsub e\isactrlsub c\isactrlsub o\isactrlsub m\isactrlsub p\isactrlsub o\isactrlsub n\isactrlsub e\isactrlsub n\isactrlsub t\isactrlsub {\isacharunderscore}{\kern0pt}\isactrlsub {\isadigit{1}}\ {\isacharcolon}{\kern0pt}{\isacharcolon}{\kern0pt}\ {\isachardoublequoteopen}BrakeComponent{\isachardoublequoteclose}\ \isakeywordTWO{where}\isanewline}%
\SNIP{definition:xbrakecomponent-1-1}{%
\ \ {\isachardoublequoteopen}x\isactrlsub b\isactrlsub r\isactrlsub a\isactrlsub k\isactrlsub e\isactrlsub c\isactrlsub o\isactrlsub m\isactrlsub p\isactrlsub o\isactrlsub n\isactrlsub e\isactrlsub n\isactrlsub t\isactrlsub {\isacharunderscore}{\kern0pt}\isactrlsub {\isadigit{1}}\ {\isasymequiv}\ {\isasymlambda}\ {\isacharunderscore}{\kern0pt}{\isachardot}{\kern0pt}\ {\isasymlfloor}{\isasymlfloor}brakecomponent\isactrlsub {\isadigit{1}}{\isasymrfloor}{\isasymrfloor}{\isachardoublequoteclose}}%
\SNIP{definition:xbrakecomponent-2-0}{%
\setisabellecontext{Brake{\isacharunderscore}{\kern0pt}System}%
\isakeywordONE{definition}\isamarkupfalse%
\ x\isactrlsub b\isactrlsub r\isactrlsub a\isactrlsub k\isactrlsub e\isactrlsub c\isactrlsub o\isactrlsub m\isactrlsub p\isactrlsub o\isactrlsub n\isactrlsub e\isactrlsub n\isactrlsub t\isactrlsub {\isacharunderscore}{\kern0pt}\isactrlsub {\isadigit{2}}\ {\isacharcolon}{\kern0pt}{\isacharcolon}{\kern0pt}\ {\isachardoublequoteopen}BrakeComponent{\isachardoublequoteclose}\ \isakeywordTWO{where}\isanewline}%
\SNIP{definition:xbrakecomponent-2-1}{%
\ \ {\isachardoublequoteopen}x\isactrlsub b\isactrlsub r\isactrlsub a\isactrlsub k\isactrlsub e\isactrlsub c\isactrlsub o\isactrlsub m\isactrlsub p\isactrlsub o\isactrlsub n\isactrlsub e\isactrlsub n\isactrlsub t\isactrlsub {\isacharunderscore}{\kern0pt}\isactrlsub {\isadigit{2}}\ {\isasymequiv}\ {\isasymlambda}\ {\isacharunderscore}{\kern0pt}{\isachardot}{\kern0pt}\ {\isasymlfloor}{\isasymlfloor}brakecomponent\isactrlsub {\isadigit{2}}{\isasymrfloor}{\isasymrfloor}{\isachardoublequoteclose}}%
\SNIP{lemmas:--0}{%
\setisabellecontext{Brake{\isacharunderscore}{\kern0pt}System}%
\isakeywordONE{lemmas}\isamarkupfalse%
{\isacharbrackleft}{\kern0pt}simp{\isacharbrackright}{\kern0pt}\ {\isacharequal}{\kern0pt}\ x\isactrlsub b\isactrlsub r\isactrlsub a\isactrlsub k\isactrlsub e\isactrlsub c\isactrlsub o\isactrlsub m\isactrlsub p\isactrlsub o\isactrlsub n\isactrlsub e\isactrlsub n\isactrlsub t\isactrlsub {\isacharunderscore}{\kern0pt}\isactrlsub {\isadigit{1}}{\isacharunderscore}{\kern0pt}def\ x\isactrlsub b\isactrlsub r\isactrlsub a\isactrlsub k\isactrlsub e\isactrlsub c\isactrlsub o\isactrlsub m\isactrlsub p\isactrlsub o\isactrlsub n\isactrlsub e\isactrlsub n\isactrlsub t\isactrlsub {\isacharunderscore}{\kern0pt}\isactrlsub {\isadigit{2}}{\isacharunderscore}{\kern0pt}def}%
\SNIP{definition:xbrakesystem-1-0}{%
\setisabellecontext{Brake{\isacharunderscore}{\kern0pt}System}%
\isakeywordONE{definition}\isamarkupfalse%
\ x\isactrlsub b\isactrlsub r\isactrlsub a\isactrlsub k\isactrlsub e\isactrlsub s\isactrlsub y\isactrlsub s\isactrlsub t\isactrlsub e\isactrlsub m\isactrlsub {\isacharunderscore}{\kern0pt}\isactrlsub {\isadigit{1}}\ {\isacharcolon}{\kern0pt}{\isacharcolon}{\kern0pt}\ {\isachardoublequoteopen}BrakeSystem{\isachardoublequoteclose}\ \isakeywordTWO{where}\isanewline}%
\SNIP{definition:xbrakesystem-1-1}{%
\ \ {\isachardoublequoteopen}x\isactrlsub b\isactrlsub r\isactrlsub a\isactrlsub k\isactrlsub e\isactrlsub s\isactrlsub y\isactrlsub s\isactrlsub t\isactrlsub e\isactrlsub m\isactrlsub {\isacharunderscore}{\kern0pt}\isactrlsub {\isadigit{1}}\ {\isasymequiv}\ {\isasymlambda}\ {\isacharunderscore}{\kern0pt}{\isachardot}{\kern0pt}\ {\isasymlfloor}{\isasymlfloor}brakesystem\isactrlsub {\isadigit{1}}{\isasymrfloor}{\isasymrfloor}{\isachardoublequoteclose}}%
\SNIP{definition:xbrakesystem-2-0}{%
\setisabellecontext{Brake{\isacharunderscore}{\kern0pt}System}%
\isakeywordONE{definition}\isamarkupfalse%
\ x\isactrlsub b\isactrlsub r\isactrlsub a\isactrlsub k\isactrlsub e\isactrlsub s\isactrlsub y\isactrlsub s\isactrlsub t\isactrlsub e\isactrlsub m\isactrlsub {\isacharunderscore}{\kern0pt}\isactrlsub {\isadigit{2}}\ {\isacharcolon}{\kern0pt}{\isacharcolon}{\kern0pt}\ {\isachardoublequoteopen}BrakeSystem{\isachardoublequoteclose}\ \isakeywordTWO{where}\isanewline}%
\SNIP{definition:xbrakesystem-2-1}{%
\ \ {\isachardoublequoteopen}x\isactrlsub b\isactrlsub r\isactrlsub a\isactrlsub k\isactrlsub e\isactrlsub s\isactrlsub y\isactrlsub s\isactrlsub t\isactrlsub e\isactrlsub m\isactrlsub {\isacharunderscore}{\kern0pt}\isactrlsub {\isadigit{2}}\ {\isasymequiv}\ {\isasymlambda}\ {\isacharunderscore}{\kern0pt}{\isachardot}{\kern0pt}\ {\isasymlfloor}{\isasymlfloor}brakesystem\isactrlsub {\isadigit{2}}{\isasymrfloor}{\isasymrfloor}{\isachardoublequoteclose}}%
\SNIP{lemmas:--0}{%
\setisabellecontext{Brake{\isacharunderscore}{\kern0pt}System}%
\isakeywordONE{lemmas}\isamarkupfalse%
{\isacharbrackleft}{\kern0pt}simp{\isacharbrackright}{\kern0pt}\ {\isacharequal}{\kern0pt}\ x\isactrlsub b\isactrlsub r\isactrlsub a\isactrlsub k\isactrlsub e\isactrlsub s\isactrlsub y\isactrlsub s\isactrlsub t\isactrlsub e\isactrlsub m\isactrlsub {\isacharunderscore}{\kern0pt}\isactrlsub {\isadigit{1}}{\isacharunderscore}{\kern0pt}def\ x\isactrlsub b\isactrlsub r\isactrlsub a\isactrlsub k\isactrlsub e\isactrlsub s\isactrlsub y\isactrlsub s\isactrlsub t\isactrlsub e\isactrlsub m\isactrlsub {\isacharunderscore}{\kern0pt}\isactrlsub {\isadigit{2}}{\isacharunderscore}{\kern0pt}def}%
\SNIP{definition:xparameter-1-0}{%
\setisabellecontext{Brake{\isacharunderscore}{\kern0pt}System}%
\isakeywordONE{definition}\isamarkupfalse%
\ x\isactrlsub p\isactrlsub a\isactrlsub r\isactrlsub a\isactrlsub m\isactrlsub e\isactrlsub t\isactrlsub e\isactrlsub r\isactrlsub {\isacharunderscore}{\kern0pt}\isactrlsub {\isadigit{1}}\ {\isacharcolon}{\kern0pt}{\isacharcolon}{\kern0pt}\ {\isachardoublequoteopen}StringParameter{\isachardoublequoteclose}\ \isakeywordTWO{where}\isanewline}%
\SNIP{definition:xparameter-1-1}{%
\ \ {\isachardoublequoteopen}x\isactrlsub p\isactrlsub a\isactrlsub r\isactrlsub a\isactrlsub m\isactrlsub e\isactrlsub t\isactrlsub e\isactrlsub r\isactrlsub {\isacharunderscore}{\kern0pt}\isactrlsub {\isadigit{1}}\ {\isasymequiv}\ {\isasymlambda}\ {\isacharunderscore}{\kern0pt}{\isachardot}{\kern0pt}\ {\isasymlfloor}{\isasymlfloor}parameter\isactrlsub {\isadigit{1}}{\isasymrfloor}{\isasymrfloor}{\isachardoublequoteclose}}%
\SNIP{definition:xparameter-2-0}{%
\setisabellecontext{Brake{\isacharunderscore}{\kern0pt}System}%
\isakeywordONE{definition}\isamarkupfalse%
\ x\isactrlsub p\isactrlsub a\isactrlsub r\isactrlsub a\isactrlsub m\isactrlsub e\isactrlsub t\isactrlsub e\isactrlsub r\isactrlsub {\isacharunderscore}{\kern0pt}\isactrlsub {\isadigit{2}}\ {\isacharcolon}{\kern0pt}{\isacharcolon}{\kern0pt}\ {\isachardoublequoteopen}StringParameter{\isachardoublequoteclose}\ \isakeywordTWO{where}\isanewline}%
\SNIP{definition:xparameter-2-1}{%
\ \ {\isachardoublequoteopen}x\isactrlsub p\isactrlsub a\isactrlsub r\isactrlsub a\isactrlsub m\isactrlsub e\isactrlsub t\isactrlsub e\isactrlsub r\isactrlsub {\isacharunderscore}{\kern0pt}\isactrlsub {\isadigit{2}}\ {\isasymequiv}\ {\isasymlambda}\ {\isacharunderscore}{\kern0pt}{\isachardot}{\kern0pt}\ {\isasymlfloor}{\isasymlfloor}parameter\isactrlsub {\isadigit{2}}{\isasymrfloor}{\isasymrfloor}{\isachardoublequoteclose}}%
\SNIP{definition:xparameter-3-0}{%
\setisabellecontext{Brake{\isacharunderscore}{\kern0pt}System}%
\isakeywordONE{definition}\isamarkupfalse%
\ x\isactrlsub p\isactrlsub a\isactrlsub r\isactrlsub a\isactrlsub m\isactrlsub e\isactrlsub t\isactrlsub e\isactrlsub r\isactrlsub {\isacharunderscore}{\kern0pt}\isactrlsub {\isadigit{3}}\ {\isacharcolon}{\kern0pt}{\isacharcolon}{\kern0pt}\ {\isachardoublequoteopen}NumericParameter{\isachardoublequoteclose}\ \isakeywordTWO{where}\isanewline}%
\SNIP{definition:xparameter-3-1}{%
\ \ {\isachardoublequoteopen}x\isactrlsub p\isactrlsub a\isactrlsub r\isactrlsub a\isactrlsub m\isactrlsub e\isactrlsub t\isactrlsub e\isactrlsub r\isactrlsub {\isacharunderscore}{\kern0pt}\isactrlsub {\isadigit{3}}\ {\isasymequiv}\ {\isasymlambda}\ {\isacharunderscore}{\kern0pt}{\isachardot}{\kern0pt}\ {\isasymlfloor}{\isasymlfloor}parameter\isactrlsub {\isadigit{3}}{\isasymrfloor}{\isasymrfloor}{\isachardoublequoteclose}}%
\SNIP{definition:xparameter-4-0}{%
\setisabellecontext{Brake{\isacharunderscore}{\kern0pt}System}%
\isakeywordONE{definition}\isamarkupfalse%
\ x\isactrlsub p\isactrlsub a\isactrlsub r\isactrlsub a\isactrlsub m\isactrlsub e\isactrlsub t\isactrlsub e\isactrlsub r\isactrlsub {\isacharunderscore}{\kern0pt}\isactrlsub {\isadigit{4}}\ {\isacharcolon}{\kern0pt}{\isacharcolon}{\kern0pt}\ {\isachardoublequoteopen}NumericParameter{\isachardoublequoteclose}\ \isakeywordTWO{where}\isanewline}%
\SNIP{definition:xparameter-4-1}{%
\ \ {\isachardoublequoteopen}x\isactrlsub p\isactrlsub a\isactrlsub r\isactrlsub a\isactrlsub m\isactrlsub e\isactrlsub t\isactrlsub e\isactrlsub r\isactrlsub {\isacharunderscore}{\kern0pt}\isactrlsub {\isadigit{4}}\ {\isasymequiv}\ {\isasymlambda}\ {\isacharunderscore}{\kern0pt}{\isachardot}{\kern0pt}\ {\isasymlfloor}{\isasymlfloor}parameter\isactrlsub {\isadigit{4}}{\isasymrfloor}{\isasymrfloor}{\isachardoublequoteclose}}%
\SNIP{lemmas:--0}{%
\setisabellecontext{Brake{\isacharunderscore}{\kern0pt}System}%
\isakeywordONE{lemmas}\isamarkupfalse%
{\isacharbrackleft}{\kern0pt}simp{\isacharbrackright}{\kern0pt}\ {\isacharequal}{\kern0pt}\ x\isactrlsub p\isactrlsub a\isactrlsub r\isactrlsub a\isactrlsub m\isactrlsub e\isactrlsub t\isactrlsub e\isactrlsub r\isactrlsub {\isacharunderscore}{\kern0pt}\isactrlsub {\isadigit{1}}{\isacharunderscore}{\kern0pt}def\ x\isactrlsub p\isactrlsub a\isactrlsub r\isactrlsub a\isactrlsub m\isactrlsub e\isactrlsub t\isactrlsub e\isactrlsub r\isactrlsub {\isacharunderscore}{\kern0pt}\isactrlsub {\isadigit{2}}{\isacharunderscore}{\kern0pt}def\ x\isactrlsub p\isactrlsub a\isactrlsub r\isactrlsub a\isactrlsub m\isactrlsub e\isactrlsub t\isactrlsub e\isactrlsub r\isactrlsub {\isacharunderscore}{\kern0pt}\isactrlsub {\isadigit{3}}{\isacharunderscore}{\kern0pt}def\ x\isactrlsub p\isactrlsub a\isactrlsub r\isactrlsub a\isactrlsub m\isactrlsub e\isactrlsub t\isactrlsub e\isactrlsub r\isactrlsub {\isacharunderscore}{\kern0pt}\isactrlsub {\isadigit{4}}{\isacharunderscore}{\kern0pt}def}%
\SNIP{definition:xnamespace-1-0}{%
\setisabellecontext{Brake{\isacharunderscore}{\kern0pt}System}%
\isakeywordONE{definition}\isamarkupfalse%
\ x\isactrlsub n\isactrlsub a\isactrlsub m\isactrlsub e\isactrlsub s\isactrlsub p\isactrlsub a\isactrlsub c\isactrlsub e\isactrlsub {\isacharunderscore}{\kern0pt}\isactrlsub {\isadigit{1}}\ {\isacharcolon}{\kern0pt}{\isacharcolon}{\kern0pt}\ {\isachardoublequoteopen}Namespace{\isachardoublequoteclose}\ \isakeywordTWO{where}\isanewline}%
\SNIP{definition:xnamespace-1-1}{%
\ \ {\isachardoublequoteopen}x\isactrlsub n\isactrlsub a\isactrlsub m\isactrlsub e\isactrlsub s\isactrlsub p\isactrlsub a\isactrlsub c\isactrlsub e\isactrlsub {\isacharunderscore}{\kern0pt}\isactrlsub {\isadigit{1}}\ {\isasymequiv}\ {\isasymlambda}\ {\isacharunderscore}{\kern0pt}{\isachardot}{\kern0pt}\ {\isasymlfloor}{\isasymlfloor}namespace\isactrlsub {\isadigit{1}}{\isasymrfloor}{\isasymrfloor}{\isachardoublequoteclose}}%
\SNIP{definition:xnamespace-2-0}{%
\setisabellecontext{Brake{\isacharunderscore}{\kern0pt}System}%
\isakeywordONE{definition}\isamarkupfalse%
\ x\isactrlsub n\isactrlsub a\isactrlsub m\isactrlsub e\isactrlsub s\isactrlsub p\isactrlsub a\isactrlsub c\isactrlsub e\isactrlsub {\isacharunderscore}{\kern0pt}\isactrlsub {\isadigit{2}}\ {\isacharcolon}{\kern0pt}{\isacharcolon}{\kern0pt}\ {\isachardoublequoteopen}Namespace{\isachardoublequoteclose}\ \isakeywordTWO{where}\isanewline}%
\SNIP{definition:xnamespace-2-1}{%
\ \ {\isachardoublequoteopen}x\isactrlsub n\isactrlsub a\isactrlsub m\isactrlsub e\isactrlsub s\isactrlsub p\isactrlsub a\isactrlsub c\isactrlsub e\isactrlsub {\isacharunderscore}{\kern0pt}\isactrlsub {\isadigit{2}}\ {\isasymequiv}\ {\isasymlambda}\ {\isacharunderscore}{\kern0pt}{\isachardot}{\kern0pt}\ {\isasymlfloor}{\isasymlfloor}namespace\isactrlsub {\isadigit{2}}{\isasymrfloor}{\isasymrfloor}{\isachardoublequoteclose}}%
\SNIP{lemmas:--0}{%
\setisabellecontext{Brake{\isacharunderscore}{\kern0pt}System}%
\isakeywordONE{lemmas}\isamarkupfalse%
{\isacharbrackleft}{\kern0pt}simp{\isacharbrackright}{\kern0pt}\ {\isacharequal}{\kern0pt}\ x\isactrlsub n\isactrlsub a\isactrlsub m\isactrlsub e\isactrlsub s\isactrlsub p\isactrlsub a\isactrlsub c\isactrlsub e\isactrlsub {\isacharunderscore}{\kern0pt}\isactrlsub {\isadigit{1}}{\isacharunderscore}{\kern0pt}def\ x\isactrlsub n\isactrlsub a\isactrlsub m\isactrlsub e\isactrlsub s\isactrlsub p\isactrlsub a\isactrlsub c\isactrlsub e\isactrlsub {\isacharunderscore}{\kern0pt}\isactrlsub {\isadigit{2}}{\isacharunderscore}{\kern0pt}def}%
\SNIP{definition:xcad-model-1-0}{%
\setisabellecontext{Brake{\isacharunderscore}{\kern0pt}System}%
\isakeywordONE{definition}\isamarkupfalse%
\ x\isactrlsub c\isactrlsub a\isactrlsub d\isactrlsub {\isacharunderscore}{\kern0pt}\isactrlsub m\isactrlsub o\isactrlsub d\isactrlsub e\isactrlsub l\isactrlsub {\isacharunderscore}{\kern0pt}\isactrlsub {\isadigit{1}}\ {\isacharcolon}{\kern0pt}{\isacharcolon}{\kern0pt}\ {\isachardoublequoteopen}CAD{\isacharunderscore}{\kern0pt}Model{\isachardoublequoteclose}\ \isakeywordTWO{where}\isanewline}%
\SNIP{definition:xcad-model-1-1}{%
\ \ {\isachardoublequoteopen}x\isactrlsub c\isactrlsub a\isactrlsub d\isactrlsub {\isacharunderscore}{\kern0pt}\isactrlsub m\isactrlsub o\isactrlsub d\isactrlsub e\isactrlsub l\isactrlsub {\isacharunderscore}{\kern0pt}\isactrlsub {\isadigit{1}}\ {\isasymequiv}\ {\isasymlambda}\ {\isacharunderscore}{\kern0pt}{\isachardot}{\kern0pt}\ {\isasymlfloor}{\isasymlfloor}cad{\isacharunderscore}{\kern0pt}model\isactrlsub {\isadigit{1}}{\isasymrfloor}{\isasymrfloor}{\isachardoublequoteclose}}%
\SNIP{definition:xcad-model-2-0}{%
\setisabellecontext{Brake{\isacharunderscore}{\kern0pt}System}%
\isakeywordONE{definition}\isamarkupfalse%
\ x\isactrlsub c\isactrlsub a\isactrlsub d\isactrlsub {\isacharunderscore}{\kern0pt}\isactrlsub m\isactrlsub o\isactrlsub d\isactrlsub e\isactrlsub l\isactrlsub {\isacharunderscore}{\kern0pt}\isactrlsub {\isadigit{2}}\ {\isacharcolon}{\kern0pt}{\isacharcolon}{\kern0pt}\ {\isachardoublequoteopen}CAD{\isacharunderscore}{\kern0pt}Model{\isachardoublequoteclose}\ \isakeywordTWO{where}\isanewline}%
\SNIP{definition:xcad-model-2-1}{%
\ \ {\isachardoublequoteopen}x\isactrlsub c\isactrlsub a\isactrlsub d\isactrlsub {\isacharunderscore}{\kern0pt}\isactrlsub m\isactrlsub o\isactrlsub d\isactrlsub e\isactrlsub l\isactrlsub {\isacharunderscore}{\kern0pt}\isactrlsub {\isadigit{2}}\ {\isasymequiv}\ {\isasymlambda}\ {\isacharunderscore}{\kern0pt}{\isachardot}{\kern0pt}\ {\isasymlfloor}{\isasymlfloor}cad{\isacharunderscore}{\kern0pt}model\isactrlsub {\isadigit{2}}{\isasymrfloor}{\isasymrfloor}{\isachardoublequoteclose}}%
\SNIP{lemmas:--0}{%
\setisabellecontext{Brake{\isacharunderscore}{\kern0pt}System}%
\isakeywordONE{lemmas}\isamarkupfalse%
{\isacharbrackleft}{\kern0pt}simp{\isacharbrackright}{\kern0pt}\ {\isacharequal}{\kern0pt}\ x\isactrlsub c\isactrlsub a\isactrlsub d\isactrlsub {\isacharunderscore}{\kern0pt}\isactrlsub m\isactrlsub o\isactrlsub d\isactrlsub e\isactrlsub l\isactrlsub {\isacharunderscore}{\kern0pt}\isactrlsub {\isadigit{1}}{\isacharunderscore}{\kern0pt}def\ x\isactrlsub c\isactrlsub a\isactrlsub d\isactrlsub {\isacharunderscore}{\kern0pt}\isactrlsub m\isactrlsub o\isactrlsub d\isactrlsub e\isactrlsub l\isactrlsub {\isacharunderscore}{\kern0pt}\isactrlsub {\isadigit{2}}{\isacharunderscore}{\kern0pt}def}%
\SNIP{subsection:d67354-0}{%
\setisabellecontext{Brake{\isacharunderscore}{\kern0pt}System}%
\isadelimdocument
\endisadelimdocument
\isatagdocument
OCL Collect Constants\isamarkuptrue%
\endisatagdocument
\isadelimdocument
\endisadelimdocument
}%
\SNIP{text:ae157a-0}{%
\setisabellecontext{Brake{\isacharunderscore}{\kern0pt}System}%
The {\isachardot}{\kern0pt}select\ {\isacharparenleft}{\kern0pt}{\isachartilde}{\kern0pt}{\isacharparenright}{\kern0pt} machinery: a\ {\isacharunderscore}{\kern0pt}\ {\isachardot}{\kern0pt}select\ {\isacharunderscore}{\kern0pt} syntax whose
  second argument should be a concrete squiggle; since infix
  operators can be referred to as {\isacharparenleft}{\kern0pt}{\isacharless}{\kern0pt}infix{\isachargreater}{\kern0pt}{\isacharparenright}{\kern0pt} in Isabelle, this
  happens to work out nicely.\isamarkuptrue%
}%
\SNIP{consts:collect-0}{%
\setisabellecontext{Brake{\isacharunderscore}{\kern0pt}System}%
\isakeywordONE{consts}\isamarkupfalse%
\ collect\ {\isacharcolon}{\kern0pt}{\isacharcolon}{\kern0pt}\ {\isachardoublequoteopen}{\isacharparenleft}{\kern0pt}{\isasymAA}{\isacharcomma}{\kern0pt}\ {\isacharprime}{\kern0pt}a{\isacharparenright}{\kern0pt}\ val\ {\isasymRightarrow}\ {\isacharparenleft}{\kern0pt}{\isacharparenleft}{\kern0pt}{\isasymAA}{\isacharcomma}{\kern0pt}\ {\isacharprime}{\kern0pt}a{\isacharparenright}{\kern0pt}\ val\ {\isasymRightarrow}\ {\isacharparenleft}{\kern0pt}{\isasymAA}{\isacharcomma}{\kern0pt}\ {\isacharprime}{\kern0pt}b{\isacharparenright}{\kern0pt}\ val\ {\isasymRightarrow}\ Boolean{\isacharparenright}{\kern0pt}\ {\isasymRightarrow}\isanewline}%
\SNIP{consts:collect-1}{%
\ \ \ \ \ \ \ \ \ \ \ \ \ \ \ \ \ \ \ \ \ \ {\isacharparenleft}{\kern0pt}{\isasymAA}{\isacharcomma}{\kern0pt}\ Sequence{\isacharparenleft}{\kern0pt}{\isacharprime}{\kern0pt}b{\isacharparenright}{\kern0pt}{\isacharparenright}{\kern0pt}\ val{\isachardoublequoteclose}\isanewline}%
\SNIP{consts:collect-2}{%
\ \ {\isacharparenleft}{\kern0pt}{\isacartoucheopen}{\isacharunderscore}{\kern0pt}\ {\isachardot}{\kern0pt}select\ {\isacharunderscore}{\kern0pt}\ {\isacartoucheclose}\ {\isacharbrackleft}{\kern0pt}{\isadigit{1}}{\isadigit{0}}{\isacharcomma}{\kern0pt}\ {\isadigit{1}}{\isadigit{0}}{\isacharbrackright}{\kern0pt}\ {\isadigit{1}}{\isadigit{0}}{\isacharparenright}{\kern0pt}}%
\SNIP{overloading:collect-0}{%
\setisabellecontext{Brake{\isacharunderscore}{\kern0pt}System}%
\isakeywordONE{overloading}\isamarkupfalse%
\ collect\ {\isasymequiv}\ {\isachardoublequoteopen}collect{\isacharcolon}{\kern0pt}{\isacharcolon}{\kern0pt}{\isacharparenleft}{\kern0pt}{\isasymAA}{\isacharcomma}{\kern0pt}\ {\isacharprime}{\kern0pt}a{\isacharparenright}{\kern0pt}\ val\ {\isasymRightarrow}\isanewline}%
\SNIP{overloading:collect-1}{%
\ \ \ \ \ \ \ \ \ \ \ \ \ \ \ \ \ \ \ \ \ \ \ \ \ \ \ \ \ \ \ \ \ \ {\isacharparenleft}{\kern0pt}{\isacharparenleft}{\kern0pt}{\isasymAA}{\isacharcomma}{\kern0pt}\ {\isacharprime}{\kern0pt}a{\isacharcolon}{\kern0pt}{\isacharcolon}{\kern0pt}object{\isacharparenright}{\kern0pt}\ val\ {\isasymRightarrow}\ BrakeSystem\ {\isasymRightarrow}\ Boolean{\isacharparenright}{\kern0pt}\ {\isasymRightarrow}\isanewline}%
\SNIP{overloading:collect-2}{%
\ \ \ \ \ \ \ \ \ \ \ \ \ \ \ \ \ \ \ \ \ \ \ \ \ \ \ \ \ \ \ \ \ \ \ \ {\isacharparenleft}{\kern0pt}{\isasymAA}{\isacharcomma}{\kern0pt}\ Sequence{\isacharparenleft}{\kern0pt}{\isasymT}\isactrlsub B\isactrlsub r\isactrlsub a\isactrlsub k\isactrlsub e\isactrlsub S\isactrlsub y\isactrlsub s\isactrlsub t\isactrlsub e\isactrlsub m\ option\ option{\isacharparenright}{\kern0pt}{\isacharparenright}{\kern0pt}\ val{\isachardoublequoteclose}\isanewline}%
\SNIP{overloading:collect-3}{%
\isakeywordTWO{begin}}%
\SNIP{definition:collectbrakesystem-0}{%
\setisabellecontext{Brake{\isacharunderscore}{\kern0pt}System}%
\isakeywordONE{definition}\isamarkupfalse%
\ collect\isactrlsub b\isactrlsub r\isactrlsub a\isactrlsub k\isactrlsub e\isactrlsub s\isactrlsub y\isactrlsub s\isactrlsub t\isactrlsub e\isactrlsub m{\isacharcolon}{\kern0pt}\ {\isachardoublequoteopen}{\isacharparenleft}{\kern0pt}x{\isacharcolon}{\kern0pt}{\isacharcolon}{\kern0pt}{\isacharparenleft}{\kern0pt}{\isasymAA}{\isacharcomma}{\kern0pt}\ {\isacharprime}{\kern0pt}a{\isacharparenright}{\kern0pt}\ val{\isacharparenright}{\kern0pt}{\isachardot}{\kern0pt}select\isanewline}%
\SNIP{definition:collectbrakesystem-1}{%
\ \ \ \ {\isacharparenleft}{\kern0pt}sq{\isacharcolon}{\kern0pt}{\isacharcolon}{\kern0pt}{\isacharparenleft}{\kern0pt}{\isacharparenleft}{\kern0pt}{\isasymAA}{\isacharcomma}{\kern0pt}\ {\isacharprime}{\kern0pt}a{\isacharcolon}{\kern0pt}{\isacharcolon}{\kern0pt}object{\isacharparenright}{\kern0pt}\ val\ {\isasymRightarrow}\ BrakeSystem\ {\isasymRightarrow}\ Boolean{\isacharparenright}{\kern0pt}{\isacharparenright}{\kern0pt}\ {\isasymequiv}\isanewline}%
\SNIP{definition:collectbrakesystem-2}{%
\ \ \ \ \ \ \ \ BrakeSystem\ {\isachardot}{\kern0pt}allInstances{\isacharparenleft}{\kern0pt}{\isacharparenright}{\kern0pt}{\isacharminus}{\kern0pt}{\isachargreater}{\kern0pt}select\isactrlsub S\isactrlsub e\isactrlsub t{\isacharparenleft}{\kern0pt}y\ {\isacharbar}{\kern0pt}\ sq\ x\ y{\isacharparenright}{\kern0pt}{\isacharminus}{\kern0pt}{\isachargreater}{\kern0pt}asSequence\isactrlsub S\isactrlsub e\isactrlsub t{\isacharparenleft}{\kern0pt}{\isacharparenright}{\kern0pt}{\isachardoublequoteclose}}%
\SNIP{end:8dea1c-0}{%
\setisabellecontext{Brake{\isacharunderscore}{\kern0pt}System}%
\isakeywordTWO{end}\isamarkupfalse%
}%
\SNIP{overloading:collect-0}{%
\setisabellecontext{Brake{\isacharunderscore}{\kern0pt}System}%
\isakeywordONE{overloading}\isamarkupfalse%
\ collect\ {\isasymequiv}\ {\isachardoublequoteopen}collect{\isacharcolon}{\kern0pt}{\isacharcolon}{\kern0pt}{\isacharparenleft}{\kern0pt}{\isasymAA}{\isacharcomma}{\kern0pt}\ {\isacharprime}{\kern0pt}a{\isacharparenright}{\kern0pt}\ val\ {\isasymRightarrow}\isanewline}%
\SNIP{overloading:collect-1}{%
\ \ \ \ \ \ \ \ \ \ \ \ \ \ \ \ \ \ \ \ \ \ \ \ \ \ \ \ \ \ \ \ \ \ {\isacharparenleft}{\kern0pt}{\isacharparenleft}{\kern0pt}{\isasymAA}{\isacharcomma}{\kern0pt}\ {\isacharprime}{\kern0pt}a{\isacharcolon}{\kern0pt}{\isacharcolon}{\kern0pt}object{\isacharparenright}{\kern0pt}\ val\ {\isasymRightarrow}\ BrakeComponent\ {\isasymRightarrow}\ Boolean{\isacharparenright}{\kern0pt}\ {\isasymRightarrow}\isanewline}%
\SNIP{overloading:collect-2}{%
\ \ \ \ \ \ \ \ \ \ \ \ \ \ \ \ \ \ \ \ \ \ \ \ \ \ \ \ \ \ \ \ \ \ \ \ {\isacharparenleft}{\kern0pt}{\isasymAA}{\isacharcomma}{\kern0pt}\ Sequence{\isacharparenleft}{\kern0pt}{\isasymT}\isactrlsub B\isactrlsub r\isactrlsub a\isactrlsub k\isactrlsub e\isactrlsub C\isactrlsub o\isactrlsub m\isactrlsub p\isactrlsub o\isactrlsub n\isactrlsub e\isactrlsub n\isactrlsub t\ option\ option{\isacharparenright}{\kern0pt}{\isacharparenright}{\kern0pt}\ val{\isachardoublequoteclose}\isanewline}%
\SNIP{overloading:collect-3}{%
\isakeywordTWO{begin}}%
\SNIP{definition:collectbrakecomponent-0}{%
\setisabellecontext{Brake{\isacharunderscore}{\kern0pt}System}%
\isakeywordONE{definition}\isamarkupfalse%
\ collect\isactrlsub b\isactrlsub r\isactrlsub a\isactrlsub k\isactrlsub e\isactrlsub c\isactrlsub o\isactrlsub m\isactrlsub p\isactrlsub o\isactrlsub n\isactrlsub e\isactrlsub n\isactrlsub t{\isacharcolon}{\kern0pt}\ {\isachardoublequoteopen}{\isacharparenleft}{\kern0pt}x{\isacharcolon}{\kern0pt}{\isacharcolon}{\kern0pt}{\isacharparenleft}{\kern0pt}{\isasymAA}{\isacharcomma}{\kern0pt}\ {\isacharprime}{\kern0pt}a{\isacharparenright}{\kern0pt}\ val{\isacharparenright}{\kern0pt}{\isachardot}{\kern0pt}select\isanewline}%
\SNIP{definition:collectbrakecomponent-1}{%
\ \ \ \ {\isacharparenleft}{\kern0pt}sq{\isacharcolon}{\kern0pt}{\isacharcolon}{\kern0pt}{\isacharparenleft}{\kern0pt}{\isacharparenleft}{\kern0pt}{\isasymAA}{\isacharcomma}{\kern0pt}\ {\isacharprime}{\kern0pt}a{\isacharcolon}{\kern0pt}{\isacharcolon}{\kern0pt}object{\isacharparenright}{\kern0pt}\ val\ {\isasymRightarrow}\ BrakeComponent\ {\isasymRightarrow}\ Boolean{\isacharparenright}{\kern0pt}{\isacharparenright}{\kern0pt}\ {\isasymequiv}\isanewline}%
\SNIP{definition:collectbrakecomponent-2}{%
\ \ \ \ \ \ \ \ BrakeComponent\ {\isachardot}{\kern0pt}allInstances{\isacharparenleft}{\kern0pt}{\isacharparenright}{\kern0pt}{\isacharminus}{\kern0pt}{\isachargreater}{\kern0pt}select\isactrlsub S\isactrlsub e\isactrlsub t{\isacharparenleft}{\kern0pt}y\ {\isacharbar}{\kern0pt}\ sq\ x\ y{\isacharparenright}{\kern0pt}{\isacharminus}{\kern0pt}{\isachargreater}{\kern0pt}asSequence\isactrlsub S\isactrlsub e\isactrlsub t{\isacharparenleft}{\kern0pt}{\isacharparenright}{\kern0pt}{\isachardoublequoteclose}}%
\SNIP{end:8dea1c-0}{%
\setisabellecontext{Brake{\isacharunderscore}{\kern0pt}System}%
\isakeywordTWO{end}\isamarkupfalse%
}%
\SNIP{overloading:collect-0}{%
\setisabellecontext{Brake{\isacharunderscore}{\kern0pt}System}%
\isakeywordONE{overloading}\isamarkupfalse%
\ collect\ {\isasymequiv}\ {\isachardoublequoteopen}collect{\isacharcolon}{\kern0pt}{\isacharcolon}{\kern0pt}{\isacharparenleft}{\kern0pt}{\isasymAA}{\isacharcomma}{\kern0pt}\ {\isacharprime}{\kern0pt}a{\isacharparenright}{\kern0pt}\ val\ {\isasymRightarrow}\isanewline}%
\SNIP{overloading:collect-1}{%
\ \ \ \ \ \ \ \ \ \ \ \ \ \ \ \ \ \ \ \ \ \ \ \ \ \ \ \ \ \ \ \ \ \ {\isacharparenleft}{\kern0pt}{\isacharparenleft}{\kern0pt}{\isasymAA}{\isacharcomma}{\kern0pt}\ {\isacharprime}{\kern0pt}a{\isacharcolon}{\kern0pt}{\isacharcolon}{\kern0pt}object{\isacharparenright}{\kern0pt}\ val\ {\isasymRightarrow}\ Parameter\ {\isasymRightarrow}\ Boolean{\isacharparenright}{\kern0pt}\ {\isasymRightarrow}\isanewline}%
\SNIP{overloading:collect-2}{%
\ \ \ \ \ \ \ \ \ \ \ \ \ \ \ \ \ \ \ \ \ \ \ \ \ \ \ \ \ \ \ \ \ \ \ \ {\isacharparenleft}{\kern0pt}{\isasymAA}{\isacharcomma}{\kern0pt}\ Sequence{\isacharparenleft}{\kern0pt}{\isasymT}\isactrlsub P\isactrlsub a\isactrlsub r\isactrlsub a\isactrlsub m\isactrlsub e\isactrlsub t\isactrlsub e\isactrlsub r\ option\ option{\isacharparenright}{\kern0pt}{\isacharparenright}{\kern0pt}\ val{\isachardoublequoteclose}\isanewline}%
\SNIP{overloading:collect-3}{%
\isakeywordTWO{begin}}%
\SNIP{definition:collectparameter-0}{%
\setisabellecontext{Brake{\isacharunderscore}{\kern0pt}System}%
\isakeywordONE{definition}\isamarkupfalse%
\ collect\isactrlsub p\isactrlsub a\isactrlsub r\isactrlsub a\isactrlsub m\isactrlsub e\isactrlsub t\isactrlsub e\isactrlsub r{\isacharcolon}{\kern0pt}\ {\isachardoublequoteopen}{\isacharparenleft}{\kern0pt}x{\isacharcolon}{\kern0pt}{\isacharcolon}{\kern0pt}{\isacharparenleft}{\kern0pt}{\isasymAA}{\isacharcomma}{\kern0pt}\ {\isacharprime}{\kern0pt}a{\isacharparenright}{\kern0pt}\ val{\isacharparenright}{\kern0pt}{\isachardot}{\kern0pt}select\isanewline}%
\SNIP{definition:collectparameter-1}{%
\ \ \ \ {\isacharparenleft}{\kern0pt}sq{\isacharcolon}{\kern0pt}{\isacharcolon}{\kern0pt}{\isacharparenleft}{\kern0pt}{\isacharparenleft}{\kern0pt}{\isasymAA}{\isacharcomma}{\kern0pt}\ {\isacharprime}{\kern0pt}a{\isacharcolon}{\kern0pt}{\isacharcolon}{\kern0pt}object{\isacharparenright}{\kern0pt}\ val\ {\isasymRightarrow}\ Parameter\ {\isasymRightarrow}\ Boolean{\isacharparenright}{\kern0pt}{\isacharparenright}{\kern0pt}\ {\isasymequiv}\isanewline}%
\SNIP{definition:collectparameter-2}{%
\ \ \ \ \ \ \ \ Parameter\ {\isachardot}{\kern0pt}allInstances{\isacharparenleft}{\kern0pt}{\isacharparenright}{\kern0pt}{\isacharminus}{\kern0pt}{\isachargreater}{\kern0pt}select\isactrlsub S\isactrlsub e\isactrlsub t{\isacharparenleft}{\kern0pt}y\ {\isacharbar}{\kern0pt}\ sq\ x\ y{\isacharparenright}{\kern0pt}{\isacharminus}{\kern0pt}{\isachargreater}{\kern0pt}asSequence\isactrlsub S\isactrlsub e\isactrlsub t{\isacharparenleft}{\kern0pt}{\isacharparenright}{\kern0pt}{\isachardoublequoteclose}}%
\SNIP{end:8dea1c-0}{%
\setisabellecontext{Brake{\isacharunderscore}{\kern0pt}System}%
\isakeywordTWO{end}\isamarkupfalse%
}%
\SNIP{overloading:collect-0}{%
\setisabellecontext{Brake{\isacharunderscore}{\kern0pt}System}%
\isakeywordONE{overloading}\isamarkupfalse%
\ collect\ {\isasymequiv}\ {\isachardoublequoteopen}collect{\isacharcolon}{\kern0pt}{\isacharcolon}{\kern0pt}{\isacharparenleft}{\kern0pt}{\isasymAA}{\isacharcomma}{\kern0pt}\ {\isacharprime}{\kern0pt}a{\isacharparenright}{\kern0pt}\ val\ {\isasymRightarrow}\isanewline}%
\SNIP{overloading:collect-1}{%
\ \ \ \ \ \ \ \ \ \ \ \ \ \ \ \ \ \ \ \ \ \ \ \ \ \ \ \ \ \ \ \ \ \ {\isacharparenleft}{\kern0pt}{\isacharparenleft}{\kern0pt}{\isasymAA}{\isacharcomma}{\kern0pt}\ {\isacharprime}{\kern0pt}a{\isacharcolon}{\kern0pt}{\isacharcolon}{\kern0pt}object{\isacharparenright}{\kern0pt}\ val\ {\isasymRightarrow}\ Namespace\ {\isasymRightarrow}\ Boolean{\isacharparenright}{\kern0pt}\ {\isasymRightarrow}\isanewline}%
\SNIP{overloading:collect-2}{%
\ \ \ \ \ \ \ \ \ \ \ \ \ \ \ \ \ \ \ \ \ \ \ \ \ \ \ \ \ \ \ \ \ \ \ \ {\isacharparenleft}{\kern0pt}{\isasymAA}{\isacharcomma}{\kern0pt}\ Sequence{\isacharparenleft}{\kern0pt}{\isasymT}\isactrlsub N\isactrlsub a\isactrlsub m\isactrlsub e\isactrlsub s\isactrlsub p\isactrlsub a\isactrlsub c\isactrlsub e\ option\ option{\isacharparenright}{\kern0pt}{\isacharparenright}{\kern0pt}\ val{\isachardoublequoteclose}\isanewline}%
\SNIP{overloading:collect-3}{%
\isakeywordTWO{begin}}%
\SNIP{definition:collectnamespace-0}{%
\setisabellecontext{Brake{\isacharunderscore}{\kern0pt}System}%
\isakeywordONE{definition}\isamarkupfalse%
\ collect\isactrlsub n\isactrlsub a\isactrlsub m\isactrlsub e\isactrlsub s\isactrlsub p\isactrlsub a\isactrlsub c\isactrlsub e{\isacharcolon}{\kern0pt}\ {\isachardoublequoteopen}{\isacharparenleft}{\kern0pt}x{\isacharcolon}{\kern0pt}{\isacharcolon}{\kern0pt}{\isacharparenleft}{\kern0pt}{\isasymAA}{\isacharcomma}{\kern0pt}\ {\isacharprime}{\kern0pt}a{\isacharparenright}{\kern0pt}\ val{\isacharparenright}{\kern0pt}{\isachardot}{\kern0pt}select\isanewline}%
\SNIP{definition:collectnamespace-1}{%
\ \ \ \ {\isacharparenleft}{\kern0pt}sq{\isacharcolon}{\kern0pt}{\isacharcolon}{\kern0pt}{\isacharparenleft}{\kern0pt}{\isacharparenleft}{\kern0pt}{\isasymAA}{\isacharcomma}{\kern0pt}\ {\isacharprime}{\kern0pt}a{\isacharcolon}{\kern0pt}{\isacharcolon}{\kern0pt}object{\isacharparenright}{\kern0pt}\ val\ {\isasymRightarrow}\ Namespace\ {\isasymRightarrow}\ Boolean{\isacharparenright}{\kern0pt}{\isacharparenright}{\kern0pt}\ {\isasymequiv}\isanewline}%
\SNIP{definition:collectnamespace-2}{%
\ \ \ \ \ \ \ \ Namespace\ {\isachardot}{\kern0pt}allInstances{\isacharparenleft}{\kern0pt}{\isacharparenright}{\kern0pt}{\isacharminus}{\kern0pt}{\isachargreater}{\kern0pt}select\isactrlsub S\isactrlsub e\isactrlsub t{\isacharparenleft}{\kern0pt}y\ {\isacharbar}{\kern0pt}\ sq\ x\ y{\isacharparenright}{\kern0pt}{\isacharminus}{\kern0pt}{\isachargreater}{\kern0pt}asSequence\isactrlsub S\isactrlsub e\isactrlsub t{\isacharparenleft}{\kern0pt}{\isacharparenright}{\kern0pt}{\isachardoublequoteclose}}%
\SNIP{end:8dea1c-0}{%
\setisabellecontext{Brake{\isacharunderscore}{\kern0pt}System}%
\isakeywordTWO{end}\isamarkupfalse%
}%
\SNIP{overloading:collect-0}{%
\setisabellecontext{Brake{\isacharunderscore}{\kern0pt}System}%
\isakeywordONE{overloading}\isamarkupfalse%
\ collect\ {\isasymequiv}\ {\isachardoublequoteopen}collect{\isacharcolon}{\kern0pt}{\isacharcolon}{\kern0pt}{\isacharparenleft}{\kern0pt}{\isasymAA}{\isacharcomma}{\kern0pt}\ {\isacharprime}{\kern0pt}a{\isacharparenright}{\kern0pt}\ val\ {\isasymRightarrow}\isanewline}%
\SNIP{overloading:collect-1}{%
\ \ \ \ \ \ \ \ \ \ \ \ \ \ \ \ \ \ \ \ \ \ \ \ \ \ \ \ \ \ \ \ \ \ {\isacharparenleft}{\kern0pt}{\isacharparenleft}{\kern0pt}{\isasymAA}{\isacharcomma}{\kern0pt}\ {\isacharprime}{\kern0pt}a{\isacharcolon}{\kern0pt}{\isacharcolon}{\kern0pt}object{\isacharparenright}{\kern0pt}\ val\ {\isasymRightarrow}\ CAD{\isacharunderscore}{\kern0pt}Model\ {\isasymRightarrow}\ Boolean{\isacharparenright}{\kern0pt}\ {\isasymRightarrow}\isanewline}%
\SNIP{overloading:collect-2}{%
\ \ \ \ \ \ \ \ \ \ \ \ \ \ \ \ \ \ \ \ \ \ \ \ \ \ \ \ \ \ \ \ \ \ \ \ {\isacharparenleft}{\kern0pt}{\isasymAA}{\isacharcomma}{\kern0pt}\ Sequence{\isacharparenleft}{\kern0pt}{\isasymT}\isactrlsub C\isactrlsub A\isactrlsub D\isactrlsub {\isacharunderscore}{\kern0pt}\isactrlsub M\isactrlsub o\isactrlsub d\isactrlsub e\isactrlsub l\ option\ option{\isacharparenright}{\kern0pt}{\isacharparenright}{\kern0pt}\ val{\isachardoublequoteclose}\isanewline}%
\SNIP{overloading:collect-3}{%
\isakeywordTWO{begin}}%
\SNIP{definition:collectcadmodel-0}{%
\setisabellecontext{Brake{\isacharunderscore}{\kern0pt}System}%
\isakeywordONE{definition}\isamarkupfalse%
\ collect\isactrlsub c\isactrlsub a\isactrlsub d\isactrlsub m\isactrlsub o\isactrlsub d\isactrlsub e\isactrlsub l{\isacharcolon}{\kern0pt}\ {\isachardoublequoteopen}{\isacharparenleft}{\kern0pt}x{\isacharcolon}{\kern0pt}{\isacharcolon}{\kern0pt}{\isacharparenleft}{\kern0pt}{\isasymAA}{\isacharcomma}{\kern0pt}\ {\isacharprime}{\kern0pt}a{\isacharparenright}{\kern0pt}\ val{\isacharparenright}{\kern0pt}{\isachardot}{\kern0pt}select\isanewline}%
\SNIP{definition:collectcadmodel-1}{%
\ \ \ \ {\isacharparenleft}{\kern0pt}sq{\isacharcolon}{\kern0pt}{\isacharcolon}{\kern0pt}{\isacharparenleft}{\kern0pt}{\isacharparenleft}{\kern0pt}{\isasymAA}{\isacharcomma}{\kern0pt}\ {\isacharprime}{\kern0pt}a{\isacharcolon}{\kern0pt}{\isacharcolon}{\kern0pt}object{\isacharparenright}{\kern0pt}\ val\ {\isasymRightarrow}\ CAD{\isacharunderscore}{\kern0pt}Model\ {\isasymRightarrow}\ Boolean{\isacharparenright}{\kern0pt}{\isacharparenright}{\kern0pt}\ {\isasymequiv}\isanewline}%
\SNIP{definition:collectcadmodel-2}{%
\ \ \ \ \ \ \ \ CAD{\isacharunderscore}{\kern0pt}Model\ {\isachardot}{\kern0pt}allInstances{\isacharparenleft}{\kern0pt}{\isacharparenright}{\kern0pt}{\isacharminus}{\kern0pt}{\isachargreater}{\kern0pt}select\isactrlsub S\isactrlsub e\isactrlsub t{\isacharparenleft}{\kern0pt}y\ {\isacharbar}{\kern0pt}\ sq\ x\ y{\isacharparenright}{\kern0pt}{\isacharminus}{\kern0pt}{\isachargreater}{\kern0pt}asSequence\isactrlsub S\isactrlsub e\isactrlsub t{\isacharparenleft}{\kern0pt}{\isacharparenright}{\kern0pt}{\isachardoublequoteclose}}%
\SNIP{end:8dea1c-0}{%
\setisabellecontext{Brake{\isacharunderscore}{\kern0pt}System}%
\isakeywordTWO{end}\isamarkupfalse%
}%
\SNIP{export_snippets:2ae757-0}{%
\setisabellecontext{Brake{\isacharunderscore}{\kern0pt}System}%
\isakeywordONE{export{\isacharunderscore}{\kern0pt}snippets}\isamarkupfalse%
}%
\SNIP{end:8dea1c-0}{%
\setisabellecontext{Brake{\isacharunderscore}{\kern0pt}System}%
\isadelimtheory
\endisadelimtheory
\isatagtheory
\isakeywordTWO{end}\isamarkupfalse%
\endisatagtheory
\isadelimtheory
\endisadelimtheory
}%
\SNIP{section:9b839d-0}{%
\setisabellecontext{OCL{\isacharunderscore}{\kern0pt}Reactions}%
\isadelimdocument
\endisadelimdocument
\isatagdocument
Brake System Specification\isamarkuptrue%
\endisatagdocument
\isadelimdocument
\endisadelimdocument
}%
\SNIP{theory:OCL-Reactions-0}{%
\setisabellecontext{OCL{\isacharunderscore}{\kern0pt}Reactions}%
\isadelimtheory
\endisadelimtheory
\isatagtheory
\isakeywordONE{theory}\isamarkupfalse%
\ OCL{\isacharunderscore}{\kern0pt}Reactions%
\endisatagtheory
\isanewline}%
\SNIP{theory:OCL-Reactions-1}{%
\isatagtheory
\ \ \isakeywordTWO{imports}\ Brake{\isacharunderscore}{\kern0pt}System\ Latex%
\endisatagtheory
\isanewline}%
\SNIP{theory:OCL-Reactions-2}{%
\isatagtheory
\isakeywordTWO{begin}\endisatagtheory
\isadelimtheory
\endisadelimtheory
}%
\SNIP{subsection:01a7f7-0}{%
\setisabellecontext{OCL{\isacharunderscore}{\kern0pt}Reactions}%
\isadelimdocument
\endisadelimdocument
\isatagdocument
Semantics of Model Correspondence\isamarkuptrue%
\endisatagdocument
\isadelimdocument
\endisadelimdocument
}%
\SNIP{text:f56bfe-0}{%
\setisabellecontext{OCL{\isacharunderscore}{\kern0pt}Reactions}%
Notation fix for Featherweight{\isacharunderscore}{\kern0pt}OCL's operation first\isactrlsub S\isactrlsub e\isactrlsub q\isamarkuptrue%
}%
\SNIP{notation:OclFirst-0}{%
\setisabellecontext{OCL{\isacharunderscore}{\kern0pt}Reactions}%
\isakeywordONE{notation}\isamarkupfalse%
\ OclFirst\ {\isacharparenleft}{\kern0pt}{\isacartoucheopen}{\isacharunderscore}{\kern0pt}{\isacharminus}{\kern0pt}{\isachargreater}{\kern0pt}first\isactrlsub S\isactrlsub e\isactrlsub q{\isacharprime}{\kern0pt}{\isacharparenleft}{\kern0pt}{\isacharprime}{\kern0pt}{\isacharparenright}{\kern0pt}{\isacartoucheclose}{\isacharparenright}{\kern0pt}}%
\SNIP{subsubsection:236e0c-0}{%
\setisabellecontext{OCL{\isacharunderscore}{\kern0pt}Reactions}%
\isadelimdocument
\endisadelimdocument
\isatagdocument
Co-Extension Operator\isamarkuptrue%
\endisatagdocument
\isadelimdocument
\endisadelimdocument
}%
\SNIP{text:56f6b9-0}{%
\setisabellecontext{OCL{\isacharunderscore}{\kern0pt}Reactions}%
"Generic" empty co-extension\isamarkuptrue%
}%
\SNIP{definition:coextgeneric-0}{%
\setisabellecontext{OCL{\isacharunderscore}{\kern0pt}Reactions}%
\isakeywordONE{definition}\isamarkupfalse%
\ coext\isactrlsub g\isactrlsub e\isactrlsub n\isactrlsub e\isactrlsub r\isactrlsub i\isactrlsub c\ {\isacharparenleft}{\kern0pt}\isakeywordTWO{infixl}\ {\isachardoublequoteopen}{\isasymsim}\isactrlsub g\isactrlsub e\isactrlsub n\isactrlsub e\isactrlsub r\isactrlsub i\isactrlsub c{\isachardoublequoteclose}\ {\isadigit{1}}{\isadigit{0}}{\isadigit{0}}{\isacharparenright}{\kern0pt}\ \isakeywordTWO{where}\isanewline}%
\SNIP{definition:coextgeneric-1}{%
\ \ {\isachardoublequoteopen}a\ {\isasymsim}\isactrlsub g\isactrlsub e\isactrlsub n\isactrlsub e\isactrlsub r\isactrlsub i\isactrlsub c\ {\isacharparenleft}{\kern0pt}b{\isacharcolon}{\kern0pt}{\isacharcolon}{\kern0pt}{\isacharparenleft}{\kern0pt}{\isasymAA}{\isacharcomma}{\kern0pt}{\isasymlangle}{\isasymlangle}{\isacharprime}{\kern0pt}b{\isasymrangle}\isactrlsub {\isasymbottom}{\isasymrangle}\isactrlsub {\isasymbottom}{\isacharparenright}{\kern0pt}\ val{\isacharparenright}{\kern0pt}\ {\isasymequiv}\ {\isacharparenleft}{\kern0pt}{\isasymlambda}\ {\isasymtau}\ {\isacharcolon}{\kern0pt}{\isacharcolon}{\kern0pt}\ {\isasymAA}\ st{\isachardot}{\kern0pt}\ {\isasymlfloor}{\isasymlfloor}\ {\isacharparenleft}{\kern0pt}{\isasymlceil}{\isasymlceil}a\ {\isasymtau}{\isasymrceil}{\isasymrceil}{\isacharcomma}{\kern0pt}\ {\isasymlceil}{\isasymlceil}b\ {\isasymtau}{\isasymrceil}{\isasymrceil}{\isacharparenright}{\kern0pt}\ {\isasymin}\ {\isacharbraceleft}{\kern0pt}{\isacharbraceright}{\kern0pt}\ {\isasymrfloor}{\isasymrfloor}{\isacharparenright}{\kern0pt}{\isachardoublequoteclose}}%
\SNIP{text:578924-0}{%
\setisabellecontext{OCL{\isacharunderscore}{\kern0pt}Reactions}%
Concrete correspondences for BrakeComponent-to-Namespace\isamarkuptrue%
}%
\SNIP{definition:correspondencesbcns-0}{%
\setisabellecontext{OCL{\isacharunderscore}{\kern0pt}Reactions}%
\isakeywordONE{definition}\isamarkupfalse%
\ correspondences\isactrlsub b\isactrlsub c\isactrlsub n\isactrlsub s\ {\isacharcolon}{\kern0pt}{\isacharcolon}{\kern0pt}\ {\isachardoublequoteopen}{\isacharparenleft}{\kern0pt}{\isasymT}\isactrlsub B\isactrlsub r\isactrlsub a\isactrlsub k\isactrlsub e\isactrlsub C\isactrlsub o\isactrlsub m\isactrlsub p\isactrlsub o\isactrlsub n\isactrlsub e\isactrlsub n\isactrlsub t\ {\isasymtimes}\ {\isasymT}\isactrlsub N\isactrlsub a\isactrlsub m\isactrlsub e\isactrlsub s\isactrlsub p\isactrlsub a\isactrlsub c\isactrlsub e{\isacharparenright}{\kern0pt}\ set{\isachardoublequoteclose}\isanewline}%
\SNIP{definition:correspondencesbcns-1}{%
\ \ \isakeywordTWO{where}\ {\isachardoublequoteopen}correspondences\isactrlsub b\isactrlsub c\isactrlsub n\isactrlsub s\ {\isasymequiv}\ {\isacharbraceleft}{\kern0pt}{\isacharparenleft}{\kern0pt}brakecomponent\isactrlsub {\isadigit{1}}{\isacharcomma}{\kern0pt}\ namespace\isactrlsub {\isadigit{1}}{\isacharparenright}{\kern0pt}{\isacharcomma}{\kern0pt}\isanewline}%
\SNIP{definition:correspondencesbcns-2}{%
\ \ \ \ \ \ \ \ \ \ \ \ \ \ \ \ \ \ \ \ \ \ \ \ \ \ \ \ \ \ {\isacharparenleft}{\kern0pt}brakecomponent\isactrlsub {\isadigit{2}}{\isacharcomma}{\kern0pt}\ namespace\isactrlsub {\isadigit{2}}{\isacharparenright}{\kern0pt}{\isacharbraceright}{\kern0pt}{\isachardoublequoteclose}}%
\SNIP{text:387631-0}{%
\setisabellecontext{OCL{\isacharunderscore}{\kern0pt}Reactions}%
Concrete correspondences for Namespace-to-BrakeComponent\isamarkuptrue%
}%
\SNIP{definition:correspondencesnsbc-0}{%
\setisabellecontext{OCL{\isacharunderscore}{\kern0pt}Reactions}%
\isakeywordONE{definition}\isamarkupfalse%
\ correspondences\isactrlsub n\isactrlsub s\isactrlsub b\isactrlsub c\ {\isacharcolon}{\kern0pt}{\isacharcolon}{\kern0pt}\ {\isachardoublequoteopen}{\isacharparenleft}{\kern0pt}{\isasymT}\isactrlsub N\isactrlsub a\isactrlsub m\isactrlsub e\isactrlsub s\isactrlsub p\isactrlsub a\isactrlsub c\isactrlsub e\ {\isasymtimes}\ {\isasymT}\isactrlsub B\isactrlsub r\isactrlsub a\isactrlsub k\isactrlsub e\isactrlsub C\isactrlsub o\isactrlsub m\isactrlsub p\isactrlsub o\isactrlsub n\isactrlsub e\isactrlsub n\isactrlsub t{\isacharparenright}{\kern0pt}\ set{\isachardoublequoteclose}\isanewline}%
\SNIP{definition:correspondencesnsbc-1}{%
\ \ \isakeywordTWO{where}\ {\isachardoublequoteopen}correspondences\isactrlsub n\isactrlsub s\isactrlsub b\isactrlsub c\ {\isasymequiv}\ {\isacharbraceleft}{\kern0pt}{\isacharparenleft}{\kern0pt}namespace\isactrlsub {\isadigit{1}}{\isacharcomma}{\kern0pt}\ brakecomponent\isactrlsub {\isadigit{1}}{\isacharparenright}{\kern0pt}{\isacharcomma}{\kern0pt}\isanewline}%
\SNIP{definition:correspondencesnsbc-2}{%
\ \ \ \ \ \ \ \ \ \ \ \ \ \ \ \ \ \ \ \ \ \ \ \ \ \ \ \ \ \ {\isacharparenleft}{\kern0pt}namespace\isactrlsub {\isadigit{2}}{\isacharcomma}{\kern0pt}\ brakecomponent\isactrlsub {\isadigit{2}}{\isacharparenright}{\kern0pt}{\isacharbraceright}{\kern0pt}{\isachardoublequoteclose}}%
\SNIP{text:9b8ee7-0}{%
\setisabellecontext{OCL{\isacharunderscore}{\kern0pt}Reactions}%
Co-extension operators for previously defined correspondences\isamarkuptrue%
}%
\SNIP{definition:coextbcns-0}{%
\setisabellecontext{OCL{\isacharunderscore}{\kern0pt}Reactions}%
\isakeywordONE{definition}\isamarkupfalse%
\ coext\isactrlsub b\isactrlsub c\isactrlsub n\isactrlsub s\ {\isacharcolon}{\kern0pt}{\isacharcolon}{\kern0pt}\ {\isachardoublequoteopen}{\isacharbrackleft}{\kern0pt}BrakeComponent{\isacharcomma}{\kern0pt}\ Namespace{\isacharbrackright}{\kern0pt}\ {\isasymRightarrow}\ Boolean{\isachardoublequoteclose}\isanewline}%
\SNIP{definition:coextbcns-1}{%
\ \ \ \ {\isacharparenleft}{\kern0pt}\isakeywordTWO{infixl}\ {\isachardoublequoteopen}{\isasymsim}\isactrlsub b\isactrlsub c\isactrlsub n\isactrlsub s{\isachardoublequoteclose}\ {\isadigit{1}}{\isadigit{0}}{\isadigit{0}}{\isacharparenright}{\kern0pt}\ \isakeywordTWO{where}\ {\isachardoublequoteopen}a\ {\isasymsim}\isactrlsub b\isactrlsub c\isactrlsub n\isactrlsub s\ b\ {\isasymequiv}\isanewline}%
\SNIP{definition:coextbcns-2}{%
\ \ \ \ \ \ \ \ {\isacharparenleft}{\kern0pt}{\isasymlambda}\ {\isasymtau}\ {\isacharcolon}{\kern0pt}{\isacharcolon}{\kern0pt}\ {\isasymAA}\ st{\isachardot}{\kern0pt}\ {\isasymlfloor}{\isasymlfloor}\ {\isacharparenleft}{\kern0pt}{\isasymlceil}{\isasymlceil}a\ {\isasymtau}{\isasymrceil}{\isasymrceil}{\isacharcomma}{\kern0pt}\ {\isasymlceil}{\isasymlceil}b\ {\isasymtau}{\isasymrceil}{\isasymrceil}{\isacharparenright}{\kern0pt}\ {\isasymin}\ correspondences\isactrlsub b\isactrlsub c\isactrlsub n\isactrlsub s\ {\isasymrfloor}{\isasymrfloor}{\isacharparenright}{\kern0pt}{\isachardoublequoteclose}}%
\SNIP{definition:coextnsbc-0}{%
\setisabellecontext{OCL{\isacharunderscore}{\kern0pt}Reactions}%
\isakeywordONE{definition}\isamarkupfalse%
\ coext\isactrlsub n\isactrlsub s\isactrlsub b\isactrlsub c\ {\isacharcolon}{\kern0pt}{\isacharcolon}{\kern0pt}\ {\isachardoublequoteopen}{\isacharbrackleft}{\kern0pt}Namespace{\isacharcomma}{\kern0pt}\ BrakeComponent{\isacharbrackright}{\kern0pt}\ {\isasymRightarrow}\ Boolean{\isachardoublequoteclose}\isanewline}%
\SNIP{definition:coextnsbc-1}{%
\ \ \ \ {\isacharparenleft}{\kern0pt}\isakeywordTWO{infixl}\ {\isachardoublequoteopen}{\isasymsim}\isactrlsub n\isactrlsub s\isactrlsub b\isactrlsub c{\isachardoublequoteclose}\ {\isadigit{1}}{\isadigit{0}}{\isadigit{0}}{\isacharparenright}{\kern0pt}\ \isakeywordTWO{where}\ {\isachardoublequoteopen}a\ {\isasymsim}\isactrlsub n\isactrlsub s\isactrlsub b\isactrlsub c\ b\ {\isasymequiv}\isanewline}%
\SNIP{definition:coextnsbc-2}{%
\ \ \ \ \ \ \ \ {\isacharparenleft}{\kern0pt}{\isasymlambda}\ {\isasymtau}\ {\isacharcolon}{\kern0pt}{\isacharcolon}{\kern0pt}\ {\isasymAA}\ st{\isachardot}{\kern0pt}\ {\isasymlfloor}{\isasymlfloor}\ {\isacharparenleft}{\kern0pt}{\isasymlceil}{\isasymlceil}a\ {\isasymtau}{\isasymrceil}{\isasymrceil}{\isacharcomma}{\kern0pt}\ {\isasymlceil}{\isasymlceil}b\ {\isasymtau}{\isasymrceil}{\isasymrceil}{\isacharparenright}{\kern0pt}\ {\isasymin}\ correspondences\isactrlsub n\isactrlsub s\isactrlsub b\isactrlsub c\ {\isasymrfloor}{\isasymrfloor}{\isacharparenright}{\kern0pt}{\isachardoublequoteclose}}%
\SNIP{text:f672e4-0}{%
\setisabellecontext{OCL{\isacharunderscore}{\kern0pt}Reactions}%
Co-extension constant for overloading\isamarkuptrue%
}%
\SNIP{consts:squiggle-0}{%
\setisabellecontext{OCL{\isacharunderscore}{\kern0pt}Reactions}%
\isakeywordONE{consts}\isamarkupfalse%
\ squiggle\ {\isacharcolon}{\kern0pt}{\isacharcolon}{\kern0pt}\ {\isachardoublequoteopen}{\isacharbrackleft}{\kern0pt}{\isacharparenleft}{\kern0pt}{\isasymAA}{\isacharcomma}{\kern0pt}\ {\isacharprime}{\kern0pt}{\isasymalpha}\ option\ option{\isacharparenright}{\kern0pt}\ val{\isacharcomma}{\kern0pt}{\isacharparenleft}{\kern0pt}{\isasymAA}{\isacharcomma}{\kern0pt}\ {\isacharprime}{\kern0pt}{\isasymbeta}\ option\ option{\isacharparenright}{\kern0pt}\ val{\isacharbrackright}{\kern0pt}\isanewline}%
\SNIP{consts:squiggle-1}{%
\ \ \ \ \ \ \ \ \ \ \ \ \ \ \ \ \ \ \ \ \ \ \ \ {\isasymRightarrow}\ Boolean{\isachardoublequoteclose}\ {\isacharparenleft}{\kern0pt}\isakeywordTWO{infixl}\ {\isachardoublequoteopen}{\isasymsim}{\isachardoublequoteclose}\ {\isadigit{1}}{\isadigit{0}}{\isadigit{0}}{\isacharparenright}{\kern0pt}}%
\SNIP{overloading:squiggle-0}{%
\setisabellecontext{OCL{\isacharunderscore}{\kern0pt}Reactions}%
\isakeywordONE{overloading}\isamarkupfalse%
\ squiggle\ {\isasymequiv}\ {\isachardoublequoteopen}squiggle\ {\isacharcolon}{\kern0pt}{\isacharcolon}{\kern0pt}\ {\isacharbrackleft}{\kern0pt}BrakeComponent{\isacharcomma}{\kern0pt}\ Namespace{\isacharbrackright}{\kern0pt}\ {\isasymRightarrow}\ Boolean{\isachardoublequoteclose}\isanewline}%
\SNIP{overloading:squiggle-1}{%
\isakeywordTWO{begin}}%
\SNIP{definition:squigglebcns-0}{%
\setisabellecontext{OCL{\isacharunderscore}{\kern0pt}Reactions}%
\isakeywordONE{definition}\isamarkupfalse%
\ squiggle\isactrlsub b\isactrlsub c\isactrlsub n\isactrlsub s{\isacharbrackleft}{\kern0pt}code{\isacharunderscore}{\kern0pt}unfold{\isacharbrackright}{\kern0pt}{\isacharcolon}{\kern0pt}\isanewline}%
\SNIP{definition:squigglebcns-1}{%
\ \ \ \ {\isachardoublequoteopen}{\isacharparenleft}{\kern0pt}a{\isacharcolon}{\kern0pt}{\isacharcolon}{\kern0pt}BrakeComponent{\isacharparenright}{\kern0pt}\ {\isasymsim}\ {\isacharparenleft}{\kern0pt}b{\isacharcolon}{\kern0pt}{\isacharcolon}{\kern0pt}Namespace{\isacharparenright}{\kern0pt}\ {\isasymequiv}\ a\ {\isasymsim}\isactrlsub b\isactrlsub c\isactrlsub n\isactrlsub s\ b{\isachardoublequoteclose}}%
\SNIP{end:d2b567-0}{%
\setisabellecontext{OCL{\isacharunderscore}{\kern0pt}Reactions}%
\isakeywordTWO{end}\isamarkupfalse%
}%
\SNIP{overloading:squiggle-0}{%
\setisabellecontext{OCL{\isacharunderscore}{\kern0pt}Reactions}%
\isakeywordONE{overloading}\isamarkupfalse%
\ squiggle\ {\isasymequiv}\ {\isachardoublequoteopen}squiggle\ {\isacharcolon}{\kern0pt}{\isacharcolon}{\kern0pt}\ {\isacharbrackleft}{\kern0pt}Namespace{\isacharcomma}{\kern0pt}\ BrakeComponent{\isacharbrackright}{\kern0pt}\ {\isasymRightarrow}\ Boolean{\isachardoublequoteclose}\isanewline}%
\SNIP{overloading:squiggle-1}{%
\isakeywordTWO{begin}}%
\SNIP{definition:squigglensbc-0}{%
\setisabellecontext{OCL{\isacharunderscore}{\kern0pt}Reactions}%
\isakeywordONE{definition}\isamarkupfalse%
\ squiggle\isactrlsub n\isactrlsub s\isactrlsub b\isactrlsub c{\isacharbrackleft}{\kern0pt}code{\isacharunderscore}{\kern0pt}unfold{\isacharbrackright}{\kern0pt}{\isacharcolon}{\kern0pt}\isanewline}%
\SNIP{definition:squigglensbc-1}{%
\ \ \ \ {\isachardoublequoteopen}{\isacharparenleft}{\kern0pt}a{\isacharcolon}{\kern0pt}{\isacharcolon}{\kern0pt}Namespace{\isacharparenright}{\kern0pt}\ {\isasymsim}\ {\isacharparenleft}{\kern0pt}b{\isacharcolon}{\kern0pt}{\isacharcolon}{\kern0pt}BrakeComponent{\isacharparenright}{\kern0pt}\ {\isasymequiv}\ a\ {\isasymsim}\isactrlsub n\isactrlsub s\isactrlsub b\isactrlsub c\ b{\isachardoublequoteclose}}%
\SNIP{end:d2b567-0}{%
\setisabellecontext{OCL{\isacharunderscore}{\kern0pt}Reactions}%
\isakeywordTWO{end}\isamarkupfalse%
}%
\SNIP{subsubsection:1e7698-0}{%
\setisabellecontext{OCL{\isacharunderscore}{\kern0pt}Reactions}%
\isadelimdocument
\endisadelimdocument
\isatagdocument
Exemplary Assertions\isamarkuptrue%
\endisatagdocument
\isadelimdocument
\endisadelimdocument
}%
\SNIP{Assert:cedb57-0}{%
\setisabellecontext{OCL{\isacharunderscore}{\kern0pt}Reactions}%
\isakeywordONE{Assert}\isamarkupfalse%
\ {\isachardoublequoteopen}{\isasymAnd}\ {\isasymsigma}{\isacharprime}{\kern0pt}{\isacharcolon}{\kern0pt}{\isacharcolon}{\kern0pt}\ {\isasymAA}\ state{\isachardot}{\kern0pt}\ {\isacharparenleft}{\kern0pt}{\isasymsigma}{\isacharprime}{\kern0pt}{\isacharcomma}{\kern0pt}\ {\isasymsigma}{\isacharprime}{\kern0pt}{\isacharparenright}{\kern0pt}\ {\isasymTurnstile}\ x\isactrlsub b\isactrlsub r\isactrlsub a\isactrlsub k\isactrlsub e\isactrlsub c\isactrlsub o\isactrlsub m\isactrlsub p\isactrlsub o\isactrlsub n\isactrlsub e\isactrlsub n\isactrlsub t\isactrlsub {\isacharunderscore}{\kern0pt}\isactrlsub {\isadigit{1}}\ {\isasymsim}\ x\isactrlsub n\isactrlsub a\isactrlsub m\isactrlsub e\isactrlsub s\isactrlsub p\isactrlsub a\isactrlsub c\isactrlsub e\isactrlsub {\isacharunderscore}{\kern0pt}\isactrlsub {\isadigit{1}}{\isachardoublequoteclose}}%
\SNIP{Assert:9bb934-0}{%
\setisabellecontext{OCL{\isacharunderscore}{\kern0pt}Reactions}%
\isakeywordONE{Assert}\isamarkupfalse%
\ {\isachardoublequoteopen}{\isasymAnd}\ {\isasymsigma}{\isacharprime}{\kern0pt}{\isacharcolon}{\kern0pt}{\isacharcolon}{\kern0pt}\ {\isasymAA}\ state{\isachardot}{\kern0pt}\ {\isacharparenleft}{\kern0pt}{\isasymsigma}{\isacharprime}{\kern0pt}{\isacharcomma}{\kern0pt}\ {\isasymsigma}{\isacharprime}{\kern0pt}{\isacharparenright}{\kern0pt}\ {\isasymTurnstile}\ x\isactrlsub n\isactrlsub a\isactrlsub m\isactrlsub e\isactrlsub s\isactrlsub p\isactrlsub a\isactrlsub c\isactrlsub e\isactrlsub {\isacharunderscore}{\kern0pt}\isactrlsub {\isadigit{1}}\ {\isasymsim}\ x\isactrlsub b\isactrlsub r\isactrlsub a\isactrlsub k\isactrlsub e\isactrlsub c\isactrlsub o\isactrlsub m\isactrlsub p\isactrlsub o\isactrlsub n\isactrlsub e\isactrlsub n\isactrlsub t\isactrlsub {\isacharunderscore}{\kern0pt}\isactrlsub {\isadigit{1}}{\isachardoublequoteclose}}%
\SNIP{Assert:ed05ec-0}{%
\setisabellecontext{OCL{\isacharunderscore}{\kern0pt}Reactions}%
\isakeywordONE{Assert}\isamarkupfalse%
\ {\isachardoublequoteopen}{\isasymAnd}\ {\isasymsigma}{\isacharprime}{\kern0pt}{\isacharcolon}{\kern0pt}{\isacharcolon}{\kern0pt}\ {\isasymAA}\ state{\isachardot}{\kern0pt}\ {\isacharparenleft}{\kern0pt}{\isasymsigma}{\isacharprime}{\kern0pt}{\isacharcomma}{\kern0pt}\ {\isasymsigma}{\isacharprime}{\kern0pt}{\isacharparenright}{\kern0pt}\ {\isasymTurnstile}\ x\isactrlsub b\isactrlsub r\isactrlsub a\isactrlsub k\isactrlsub e\isactrlsub c\isactrlsub o\isactrlsub m\isactrlsub p\isactrlsub o\isactrlsub n\isactrlsub e\isactrlsub n\isactrlsub t\isactrlsub {\isacharunderscore}{\kern0pt}\isactrlsub {\isadigit{2}}\ {\isasymsim}\ x\isactrlsub n\isactrlsub a\isactrlsub m\isactrlsub e\isactrlsub s\isactrlsub p\isactrlsub a\isactrlsub c\isactrlsub e\isactrlsub {\isacharunderscore}{\kern0pt}\isactrlsub {\isadigit{2}}{\isachardoublequoteclose}}%
\SNIP{Assert:c2178e-0}{%
\setisabellecontext{OCL{\isacharunderscore}{\kern0pt}Reactions}%
\isakeywordONE{Assert}\isamarkupfalse%
\ {\isachardoublequoteopen}{\isasymAnd}\ {\isasymsigma}{\isacharprime}{\kern0pt}{\isacharcolon}{\kern0pt}{\isacharcolon}{\kern0pt}\ {\isasymAA}\ state{\isachardot}{\kern0pt}\ {\isacharparenleft}{\kern0pt}{\isasymsigma}{\isacharprime}{\kern0pt}{\isacharcomma}{\kern0pt}\ {\isasymsigma}{\isacharprime}{\kern0pt}{\isacharparenright}{\kern0pt}\ {\isasymTurnstile}\ x\isactrlsub n\isactrlsub a\isactrlsub m\isactrlsub e\isactrlsub s\isactrlsub p\isactrlsub a\isactrlsub c\isactrlsub e\isactrlsub {\isacharunderscore}{\kern0pt}\isactrlsub {\isadigit{2}}\ {\isasymsim}\ x\isactrlsub b\isactrlsub r\isactrlsub a\isactrlsub k\isactrlsub e\isactrlsub c\isactrlsub o\isactrlsub m\isactrlsub p\isactrlsub o\isactrlsub n\isactrlsub e\isactrlsub n\isactrlsub t\isactrlsub {\isacharunderscore}{\kern0pt}\isactrlsub {\isadigit{2}}{\isachardoublequoteclose}}%
\SNIP{Assert:0ec200-0}{%
\setisabellecontext{OCL{\isacharunderscore}{\kern0pt}Reactions}%
\isakeywordONE{Assert}\isamarkupfalse%
\ {\isachardoublequoteopen}{\isasymAnd}\ {\isasymsigma}{\isacharprime}{\kern0pt}{\isacharcolon}{\kern0pt}{\isacharcolon}{\kern0pt}\ {\isasymAA}\ state{\isachardot}{\kern0pt}\ {\isacharparenleft}{\kern0pt}{\isasymsigma}{\isacharprime}{\kern0pt}{\isacharcomma}{\kern0pt}\ {\isasymsigma}{\isacharprime}{\kern0pt}{\isacharparenright}{\kern0pt}\ {\isasymTurnstile}\ not\ {\isacharparenleft}{\kern0pt}x\isactrlsub b\isactrlsub r\isactrlsub a\isactrlsub k\isactrlsub e\isactrlsub c\isactrlsub o\isactrlsub m\isactrlsub p\isactrlsub o\isactrlsub n\isactrlsub e\isactrlsub n\isactrlsub t\isactrlsub {\isacharunderscore}{\kern0pt}\isactrlsub {\isadigit{1}}\ {\isasymsim}\ x\isactrlsub n\isactrlsub a\isactrlsub m\isactrlsub e\isactrlsub s\isactrlsub p\isactrlsub a\isactrlsub c\isactrlsub e\isactrlsub {\isacharunderscore}{\kern0pt}\isactrlsub {\isadigit{2}}{\isacharparenright}{\kern0pt}{\isachardoublequoteclose}}%
\SNIP{Assert:1c8dc0-0}{%
\setisabellecontext{OCL{\isacharunderscore}{\kern0pt}Reactions}%
\isakeywordONE{Assert}\isamarkupfalse%
\ {\isachardoublequoteopen}{\isasymAnd}\ {\isasymsigma}{\isacharprime}{\kern0pt}{\isacharcolon}{\kern0pt}{\isacharcolon}{\kern0pt}\ {\isasymAA}\ state{\isachardot}{\kern0pt}\ {\isacharparenleft}{\kern0pt}{\isasymsigma}{\isacharprime}{\kern0pt}{\isacharcomma}{\kern0pt}\ {\isasymsigma}{\isacharprime}{\kern0pt}{\isacharparenright}{\kern0pt}\ {\isasymTurnstile}\ not\ {\isacharparenleft}{\kern0pt}x\isactrlsub n\isactrlsub a\isactrlsub m\isactrlsub e\isactrlsub s\isactrlsub p\isactrlsub a\isactrlsub c\isactrlsub e\isactrlsub {\isacharunderscore}{\kern0pt}\isactrlsub {\isadigit{2}}\ {\isasymsim}\ x\isactrlsub b\isactrlsub r\isactrlsub a\isactrlsub k\isactrlsub e\isactrlsub c\isactrlsub o\isactrlsub m\isactrlsub p\isactrlsub o\isactrlsub n\isactrlsub e\isactrlsub n\isactrlsub t\isactrlsub {\isacharunderscore}{\kern0pt}\isactrlsub {\isadigit{1}}{\isacharparenright}{\kern0pt}{\isachardoublequoteclose}}%
\SNIP{Assert:913526-0}{%
\setisabellecontext{OCL{\isacharunderscore}{\kern0pt}Reactions}%
\isakeywordONE{Assert}\isamarkupfalse%
\ {\isachardoublequoteopen}{\isasymAnd}\ {\isasymsigma}{\isacharprime}{\kern0pt}{\isacharcolon}{\kern0pt}{\isacharcolon}{\kern0pt}\ {\isasymAA}\ state{\isachardot}{\kern0pt}\ {\isacharparenleft}{\kern0pt}{\isasymsigma}{\isacharprime}{\kern0pt}{\isacharcomma}{\kern0pt}\ {\isasymsigma}{\isacharprime}{\kern0pt}{\isacharparenright}{\kern0pt}\ {\isasymTurnstile}\ not\ {\isacharparenleft}{\kern0pt}x\isactrlsub b\isactrlsub r\isactrlsub a\isactrlsub k\isactrlsub e\isactrlsub c\isactrlsub o\isactrlsub m\isactrlsub p\isactrlsub o\isactrlsub n\isactrlsub e\isactrlsub n\isactrlsub t\isactrlsub {\isacharunderscore}{\kern0pt}\isactrlsub {\isadigit{2}}\ {\isasymsim}\ x\isactrlsub n\isactrlsub a\isactrlsub m\isactrlsub e\isactrlsub s\isactrlsub p\isactrlsub a\isactrlsub c\isactrlsub e\isactrlsub {\isacharunderscore}{\kern0pt}\isactrlsub {\isadigit{1}}{\isacharparenright}{\kern0pt}{\isachardoublequoteclose}}%
\SNIP{Assert:e5d80f-0}{%
\setisabellecontext{OCL{\isacharunderscore}{\kern0pt}Reactions}%
\isakeywordONE{Assert}\isamarkupfalse%
\ {\isachardoublequoteopen}{\isasymAnd}\ {\isasymsigma}{\isacharprime}{\kern0pt}{\isacharcolon}{\kern0pt}{\isacharcolon}{\kern0pt}\ {\isasymAA}\ state{\isachardot}{\kern0pt}\ {\isacharparenleft}{\kern0pt}{\isasymsigma}{\isacharprime}{\kern0pt}{\isacharcomma}{\kern0pt}\ {\isasymsigma}{\isacharprime}{\kern0pt}{\isacharparenright}{\kern0pt}\ {\isasymTurnstile}\ not\ {\isacharparenleft}{\kern0pt}x\isactrlsub n\isactrlsub a\isactrlsub m\isactrlsub e\isactrlsub s\isactrlsub p\isactrlsub a\isactrlsub c\isactrlsub e\isactrlsub {\isacharunderscore}{\kern0pt}\isactrlsub {\isadigit{1}}\ {\isasymsim}\ x\isactrlsub b\isactrlsub r\isactrlsub a\isactrlsub k\isactrlsub e\isactrlsub c\isactrlsub o\isactrlsub m\isactrlsub p\isactrlsub o\isactrlsub n\isactrlsub e\isactrlsub n\isactrlsub t\isactrlsub {\isacharunderscore}{\kern0pt}\isactrlsub {\isadigit{2}}{\isacharparenright}{\kern0pt}{\isachardoublequoteclose}}%
\SNIP{subsection:554ace-0}{%
\setisabellecontext{OCL{\isacharunderscore}{\kern0pt}Reactions}%
\isadelimdocument
\endisadelimdocument
\isatagdocument
CAD Model One Corresponding Element (1)\isamarkuptrue%
\endisatagdocument
\isadelimdocument
\endisadelimdocument
}%
\SNIP{text:d2932d-0}{%
\setisabellecontext{OCL{\isacharunderscore}{\kern0pt}Reactions}%

\begin{lstlisting}[language=myOCL, mathescape,
  caption={CAD Model One Corresponding Element}]
context brakesystem::Brakesystem
inv: CAD::CADModel.allInstances()
    -> select(c | c $\sim$ self)
    -> size() = 1
\end{lstlisting}
\isamarkuptrue%
}%
\SNIP{definition:Corr-CAD-Modelsinv-0}{%
\setisabellecontext{OCL{\isacharunderscore}{\kern0pt}Reactions}%
\isakeywordONE{definition}\isamarkupfalse%
\ Corr{\isacharunderscore}{\kern0pt}CAD{\isacharunderscore}{\kern0pt}Models\isactrlsub i\isactrlsub n\isactrlsub v\ {\isacharcolon}{\kern0pt}{\isacharcolon}{\kern0pt}\ {\isachardoublequoteopen}CAD{\isacharunderscore}{\kern0pt}Model\ {\isasymRightarrow}\ Boolean{\isachardoublequoteclose}\ \isakeywordTWO{where}\isanewline}%
\SNIP{definition:Corr-CAD-Modelsinv-1}{%
\ {\isachardoublequoteopen}Corr{\isacharunderscore}{\kern0pt}CAD{\isacharunderscore}{\kern0pt}Models\isactrlsub i\isactrlsub n\isactrlsub v\ {\isacharparenleft}{\kern0pt}self{\isacharparenright}{\kern0pt}\ {\isasymequiv}\isanewline}%
\SNIP{definition:Corr-CAD-Modelsinv-2}{%
\ \ \ \ Namespace\ {\isachardot}{\kern0pt}allInstances{\isacharparenleft}{\kern0pt}{\isacharparenright}{\kern0pt}{\isacharminus}{\kern0pt}{\isachargreater}{\kern0pt}select\isactrlsub S\isactrlsub e\isactrlsub t{\isacharparenleft}{\kern0pt}m\ {\isacharbar}{\kern0pt}\ self\ {\isasymsim}\ m{\isacharparenright}{\kern0pt}{\isacharminus}{\kern0pt}{\isachargreater}{\kern0pt}size\isactrlsub S\isactrlsub e\isactrlsub t{\isacharparenleft}{\kern0pt}{\isacharparenright}{\kern0pt}\ {\isasymtriangleq}\ {\isasymone}{\isachardoublequoteclose}}%
\SNIP{subsection:c245f4-0}{%
\setisabellecontext{OCL{\isacharunderscore}{\kern0pt}Reactions}%
\isadelimdocument
\endisadelimdocument
\isatagdocument
Brake Component's Corresponding IDs Identical (2)\isamarkuptrue%
\endisatagdocument
\isadelimdocument
\endisadelimdocument
}%
\SNIP{text:e37b81-0}{%
\setisabellecontext{OCL{\isacharunderscore}{\kern0pt}Reactions}%

\begin{lstlisting}[language=myOCL, mathescape,
  caption={Article's Listing 7}]
context brakesystem::BrakeComponent
inv: self.select($\sim$) ->
    forAll (c | c.oclIsTypeOf(CAD::Namespace)
        and self.select($\sim$) -> size() = 1
        and self.id = self.select($\sim$) -> first().id
\end{lstlisting}
\isamarkuptrue%
}%
\SNIP{definition:Id-IDsinv-0}{%
\setisabellecontext{OCL{\isacharunderscore}{\kern0pt}Reactions}%
\isakeywordONE{definition}\isamarkupfalse%
\ Id{\isacharunderscore}{\kern0pt}IDs\isactrlsub i\isactrlsub n\isactrlsub v\ {\isacharcolon}{\kern0pt}{\isacharcolon}{\kern0pt}\ {\isachardoublequoteopen}BrakeComponent\ {\isasymRightarrow}\ Boolean{\isachardoublequoteclose}\ \isakeywordTWO{where}\isanewline}%
\SNIP{definition:Id-IDsinv-1}{%
\ \ {\isachardoublequoteopen}Id{\isacharunderscore}{\kern0pt}IDs\isactrlsub i\isactrlsub n\isactrlsub v\ {\isacharparenleft}{\kern0pt}self{\isacharparenright}{\kern0pt}\ {\isasymequiv}\isanewline}%
\SNIP{definition:Id-IDsinv-2}{%
\ \ \ \ \ \ Namespace\ {\isachardot}{\kern0pt}allInstances{\isacharparenleft}{\kern0pt}{\isacharparenright}{\kern0pt}{\isacharminus}{\kern0pt}{\isachargreater}{\kern0pt}select\isactrlsub S\isactrlsub e\isactrlsub t{\isacharparenleft}{\kern0pt}m\ {\isacharbar}{\kern0pt}\ self\ {\isasymsim}\ m{\isacharparenright}{\kern0pt}{\isacharminus}{\kern0pt}{\isachargreater}{\kern0pt}size\isactrlsub S\isactrlsub e\isactrlsub t{\isacharparenleft}{\kern0pt}{\isacharparenright}{\kern0pt}\ {\isasymtriangleq}\ {\isasymone}\ and\isanewline}%
\SNIP{definition:Id-IDsinv-3}{%
\ \ \ \ \ \ \ \ {\isacharparenleft}{\kern0pt}Namespace\ {\isachardot}{\kern0pt}allInstances{\isacharparenleft}{\kern0pt}{\isacharparenright}{\kern0pt}{\isacharminus}{\kern0pt}{\isachargreater}{\kern0pt}select\isactrlsub S\isactrlsub e\isactrlsub t{\isacharparenleft}{\kern0pt}m\ {\isacharbar}{\kern0pt}\ self\ {\isasymsim}\ m{\isacharparenright}{\kern0pt}{\isacharminus}{\kern0pt}{\isachargreater}{\kern0pt}asSequence\isactrlsub S\isactrlsub e\isactrlsub t{\isacharparenleft}{\kern0pt}{\isacharparenright}{\kern0pt}\isanewline}%
\SNIP{definition:Id-IDsinv-4}{%
\ \ \ \ \ \ \ \ \ \ {\isacharminus}{\kern0pt}{\isachargreater}{\kern0pt}first\isactrlsub S\isactrlsub e\isactrlsub q{\isacharparenleft}{\kern0pt}{\isacharparenright}{\kern0pt}{\isachardot}{\kern0pt}id\isactrlsub N\isactrlsub a\isactrlsub m\isactrlsub e\isactrlsub s\isactrlsub p\isactrlsub a\isactrlsub c\isactrlsub e\ {\isasymtriangleq}\ {\isacharparenleft}{\kern0pt}self\ {\isachardot}{\kern0pt}id\isactrlsub B\isactrlsub r\isactrlsub a\isactrlsub k\isactrlsub e\isactrlsub C\isactrlsub o\isactrlsub m\isactrlsub p\isactrlsub o\isactrlsub n\isactrlsub e\isactrlsub n\isactrlsub t{\isacharparenright}{\kern0pt}{\isacharparenright}{\kern0pt}{\isachardoublequoteclose}}%
\SNIP{subsection:2635e9-0}{%
\setisabellecontext{OCL{\isacharunderscore}{\kern0pt}Reactions}%
\isadelimdocument
\endisadelimdocument
\isatagdocument
Brake Component One Corresponding ID (3)\isamarkuptrue%
\endisatagdocument
\isadelimdocument
\endisadelimdocument
}%
\SNIP{text:d974c8-0}{%
\setisabellecontext{OCL{\isacharunderscore}{\kern0pt}Reactions}%

\begin{lstlisting}[language=myOCL, mathescape,
  caption={Brake Component One Corresponding ID}]
context brakesystem::BrakeComponent
inv: self.id = self.select($\sim$) -> first().id
\end{lstlisting}
\isamarkuptrue%
}%
\SNIP{definition:Corr-IDsinv-0}{%
\setisabellecontext{OCL{\isacharunderscore}{\kern0pt}Reactions}%
\isakeywordONE{definition}\isamarkupfalse%
\ Corr{\isacharunderscore}{\kern0pt}IDs\isactrlsub i\isactrlsub n\isactrlsub v\ {\isacharcolon}{\kern0pt}{\isacharcolon}{\kern0pt}\ {\isachardoublequoteopen}BrakeComponent\ {\isasymRightarrow}\ Boolean{\isachardoublequoteclose}\ \isakeywordTWO{where}\isanewline}%
\SNIP{definition:Corr-IDsinv-1}{%
\ \ {\isachardoublequoteopen}Corr{\isacharunderscore}{\kern0pt}IDs\isactrlsub i\isactrlsub n\isactrlsub v\ {\isacharparenleft}{\kern0pt}self{\isacharparenright}{\kern0pt}\ {\isasymequiv}\ Namespace\ {\isachardot}{\kern0pt}allInstances{\isacharparenleft}{\kern0pt}{\isacharparenright}{\kern0pt}{\isacharminus}{\kern0pt}{\isachargreater}{\kern0pt}select\isactrlsub S\isactrlsub e\isactrlsub t{\isacharparenleft}{\kern0pt}m\ {\isacharbar}{\kern0pt}\ self\ {\isasymsim}\ m{\isacharparenright}{\kern0pt}\isanewline}%
\SNIP{definition:Corr-IDsinv-2}{%
\ \ \ \ \ \ {\isacharminus}{\kern0pt}{\isachargreater}{\kern0pt}asSequence\isactrlsub S\isactrlsub e\isactrlsub t{\isacharparenleft}{\kern0pt}{\isacharparenright}{\kern0pt}{\isacharminus}{\kern0pt}{\isachargreater}{\kern0pt}first\isactrlsub S\isactrlsub e\isactrlsub q{\isacharparenleft}{\kern0pt}{\isacharparenright}{\kern0pt}{\isachardot}{\kern0pt}id\isactrlsub N\isactrlsub a\isactrlsub m\isactrlsub e\isactrlsub s\isactrlsub p\isactrlsub a\isactrlsub c\isactrlsub e\ {\isasymtriangleq}\ {\isacharparenleft}{\kern0pt}self\ {\isachardot}{\kern0pt}id\isactrlsub B\isactrlsub r\isactrlsub a\isactrlsub k\isactrlsub e\isactrlsub C\isactrlsub o\isactrlsub m\isactrlsub p\isactrlsub o\isactrlsub n\isactrlsub e\isactrlsub n\isactrlsub t{\isacharparenright}{\kern0pt}{\isachardoublequoteclose}}%
\SNIP{subsection:517253-0}{%
\setisabellecontext{OCL{\isacharunderscore}{\kern0pt}Reactions}%
\isadelimdocument
\endisadelimdocument
\isatagdocument
Brake Component's Corresponding OEM Numbers (4)\isamarkuptrue%
\endisatagdocument
\isadelimdocument
\endisadelimdocument
}%
\SNIP{text:142566-0}{%
\setisabellecontext{OCL{\isacharunderscore}{\kern0pt}Reactions}%

\begin{lstlisting}[language=myOCL, mathescape,
  caption={Article's Listing 8}]
context brakesystem :: BrakeComponent
inv: self.select($\sim$).parameters ->
    select (p | p.name = "OEM Number").value =
        self.OEM_Number
\end{lstlisting}
\isamarkuptrue%
}%
\SNIP{definition:OEM-number-String-0}{%
\setisabellecontext{OCL{\isacharunderscore}{\kern0pt}Reactions}%
\isakeywordONE{definition}\isamarkupfalse%
\ OEM{\isacharunderscore}{\kern0pt}number{\isacharunderscore}{\kern0pt}String\ {\isacharcolon}{\kern0pt}{\isacharcolon}{\kern0pt}{\isachardoublequoteopen}String{\isachardoublequoteclose}\ {\isacharparenleft}{\kern0pt}{\isacartoucheopen}{\isasymo}{\isasyme}{\isasymm}\ {\isasymn}{\isasymu}{\isasymm}{\isasymb}{\isasyme}{\isasymr}{\isacartoucheclose}{\isacharparenright}{\kern0pt}\ \isakeywordTWO{where}\isanewline}%
\SNIP{definition:OEM-number-String-1}{%
\ \ {\isachardoublequoteopen}{\isasymo}{\isasyme}{\isasymm}\ {\isasymn}{\isasymu}{\isasymm}{\isasymb}{\isasyme}{\isasymr}\ {\isacharequal}{\kern0pt}\ {\isacharparenleft}{\kern0pt}{\isasymlambda}\ {\isacharunderscore}{\kern0pt}\ {\isachardot}{\kern0pt}\ {\isasymlfloor}{\isasymlfloor}{\isacharprime}{\kern0pt}{\isacharprime}{\kern0pt}OEM{\isacharunderscore}{\kern0pt}number{\isacharprime}{\kern0pt}{\isacharprime}{\kern0pt}{\isasymrfloor}{\isasymrfloor}{\isacharparenright}{\kern0pt}{\isachardoublequoteclose}}%
\SNIP{definition:Id-OEMsinv-0}{%
\setisabellecontext{OCL{\isacharunderscore}{\kern0pt}Reactions}%
\isakeywordONE{definition}\isamarkupfalse%
\ Id{\isacharunderscore}{\kern0pt}OEMs\isactrlsub i\isactrlsub n\isactrlsub v\ {\isacharcolon}{\kern0pt}{\isacharcolon}{\kern0pt}\ {\isachardoublequoteopen}BrakeComponent\ {\isasymRightarrow}\ Boolean{\isachardoublequoteclose}\ \isakeywordTWO{where}\isanewline}%
\SNIP{definition:Id-OEMsinv-1}{%
\ \ {\isachardoublequoteopen}Id{\isacharunderscore}{\kern0pt}OEMs\isactrlsub i\isactrlsub n\isactrlsub v\ {\isacharparenleft}{\kern0pt}self{\isacharparenright}{\kern0pt}\ {\isasymequiv}\isanewline}%
\SNIP{definition:Id-OEMsinv-2}{%
\ \ \ \ {\isacharparenleft}{\kern0pt}{\isacharparenleft}{\kern0pt}Namespace\ {\isachardot}{\kern0pt}allInstances{\isacharparenleft}{\kern0pt}{\isacharparenright}{\kern0pt}{\isacharminus}{\kern0pt}{\isachargreater}{\kern0pt}select\isactrlsub S\isactrlsub e\isactrlsub t{\isacharparenleft}{\kern0pt}m{\isacharbar}{\kern0pt}self\ {\isasymsim}\ m{\isacharparenright}{\kern0pt}\isanewline}%
\SNIP{definition:Id-OEMsinv-3}{%
\ \ \ \ \ \ \ \ {\isacharminus}{\kern0pt}{\isachargreater}{\kern0pt}asSequence\isactrlsub S\isactrlsub e\isactrlsub t{\isacharparenleft}{\kern0pt}{\isacharparenright}{\kern0pt}{\isacharminus}{\kern0pt}{\isachargreater}{\kern0pt}first\isactrlsub S\isactrlsub e\isactrlsub q{\isacharparenleft}{\kern0pt}{\isacharparenright}{\kern0pt}{\isachardot}{\kern0pt}parameters\isanewline}%
\SNIP{definition:Id-OEMsinv-4}{%
\ \ \ \ \ \ \ \ {\isacharminus}{\kern0pt}{\isachargreater}{\kern0pt}select\isactrlsub S\isactrlsub e\isactrlsub t{\isacharparenleft}{\kern0pt}c\ {\isacharbar}{\kern0pt}\ c\ {\isachardot}{\kern0pt}name\isactrlsub P\isactrlsub a\isactrlsub r\isactrlsub a\isactrlsub m\isactrlsub e\isactrlsub t\isactrlsub e\isactrlsub r\ {\isasymdoteq}\ {\isasymo}{\isasyme}{\isasymm}\ {\isasymn}{\isasymu}{\isasymm}{\isasymb}{\isasyme}{\isasymr}{\isacharparenright}{\kern0pt}\isanewline}%
\SNIP{definition:Id-OEMsinv-5}{%
\ \ \ \ \ \ \ \ {\isacharminus}{\kern0pt}{\isachargreater}{\kern0pt}asSequence\isactrlsub S\isactrlsub e\isactrlsub t{\isacharparenleft}{\kern0pt}{\isacharparenright}{\kern0pt}{\isacharminus}{\kern0pt}{\isachargreater}{\kern0pt}first\isactrlsub S\isactrlsub e\isactrlsub q{\isacharparenleft}{\kern0pt}{\isacharparenright}{\kern0pt}\isanewline}%
\SNIP{definition:Id-OEMsinv-6}{%
\ \ \ \ \ \ \ \ {\isachardot}{\kern0pt}oclAsType{\isacharparenleft}{\kern0pt}NumericParameter{\isacharparenright}{\kern0pt}\ {\isachardot}{\kern0pt}value\isactrlsub N\isactrlsub u\isactrlsub m\isactrlsub e\isactrlsub r\isactrlsub i\isactrlsub c\isactrlsub P\isactrlsub a\isactrlsub r\isactrlsub a\isactrlsub m\isactrlsub e\isactrlsub t\isactrlsub e\isactrlsub r{\isacharparenright}{\kern0pt}{\isacharparenright}{\kern0pt}\isanewline}%
\SNIP{definition:Id-OEMsinv-7}{%
\ \ \ \ \ \ {\isasymtriangleq}\ {\isacharparenleft}{\kern0pt}{\isacharparenleft}{\kern0pt}self\ {\isachardot}{\kern0pt}OEM{\isacharunderscore}{\kern0pt}number\isactrlsub B\isactrlsub r\isactrlsub a\isactrlsub k\isactrlsub e\isactrlsub C\isactrlsub o\isactrlsub m\isactrlsub p\isactrlsub o\isactrlsub n\isactrlsub e\isactrlsub n\isactrlsub t{\isacharparenright}{\kern0pt}{\isacharminus}{\kern0pt}{\isachargreater}{\kern0pt}oclAsType\isactrlsub I\isactrlsub n\isactrlsub t{\isacharparenleft}{\kern0pt}Real{\isacharparenright}{\kern0pt}{\isacharparenright}{\kern0pt}{\isachardoublequoteclose}}%
\SNIP{subsection:1f1392-0}{%
\setisabellecontext{OCL{\isacharunderscore}{\kern0pt}Reactions}%
\isadelimdocument
\endisadelimdocument
\isatagdocument
Brake Component's Corresp. Specification Types (5)\isamarkuptrue%
\endisatagdocument
\isadelimdocument
\endisadelimdocument
}%
\SNIP{text:c8d083-0}{%
\setisabellecontext{OCL{\isacharunderscore}{\kern0pt}Reactions}%

\begin{lstlisting}[language=myOCL, mathescape,
  caption={Article's Listing 9}]
context brakesystem::BrakeComponent
inv: self.select($\sim$).parameters ->
    select(p | p.name = "Specification Type").value =
        self.Specification_Type
\end{lstlisting}
\isamarkuptrue%
}%
\SNIP{definition:SpecificationType-String-0}{%
\setisabellecontext{OCL{\isacharunderscore}{\kern0pt}Reactions}%
\isakeywordONE{definition}\isamarkupfalse%
\ SpecificationType{\isacharunderscore}{\kern0pt}String\ {\isacharcolon}{\kern0pt}{\isacharcolon}{\kern0pt}{\isachardoublequoteopen}String{\isachardoublequoteclose}\ {\isacharparenleft}{\kern0pt}{\isacartoucheopen}{\isasyms}{\isasymp}{\isasyme}{\isasymc}{\isasymi}{\isasymf}{\isasymi}{\isasymc}{\isasyma}{\isasymt}{\isasymi}{\isasymo}{\isasymn}\ {\isasymt}{\isasymy}{\isasymp}{\isasyme}{\isacartoucheclose}{\isacharparenright}{\kern0pt}\ \isakeywordTWO{where}\isanewline}%
\SNIP{definition:SpecificationType-String-1}{%
\ \ {\isachardoublequoteopen}{\isasyms}{\isasymp}{\isasyme}{\isasymc}{\isasymi}{\isasymf}{\isasymi}{\isasymc}{\isasyma}{\isasymt}{\isasymi}{\isasymo}{\isasymn}\ {\isasymt}{\isasymy}{\isasymp}{\isasyme}\ {\isacharequal}{\kern0pt}\ {\isacharparenleft}{\kern0pt}{\isasymlambda}\ {\isacharunderscore}{\kern0pt}\ {\isachardot}{\kern0pt}\ {\isasymlfloor}{\isasymlfloor}{\isacharprime}{\kern0pt}{\isacharprime}{\kern0pt}specificationType{\isacharprime}{\kern0pt}{\isacharprime}{\kern0pt}{\isasymrfloor}{\isasymrfloor}{\isacharparenright}{\kern0pt}{\isachardoublequoteclose}}%
\SNIP{definition:Id-Specsinv-0}{%
\setisabellecontext{OCL{\isacharunderscore}{\kern0pt}Reactions}%
\isakeywordONE{definition}\isamarkupfalse%
\ Id{\isacharunderscore}{\kern0pt}Specs\isactrlsub i\isactrlsub n\isactrlsub v\ {\isacharcolon}{\kern0pt}{\isacharcolon}{\kern0pt}\ {\isachardoublequoteopen}BrakeComponent\ {\isasymRightarrow}\ Boolean{\isachardoublequoteclose}\ \isakeywordTWO{where}\isanewline}%
\SNIP{definition:Id-Specsinv-1}{%
\ \ {\isachardoublequoteopen}Id{\isacharunderscore}{\kern0pt}Specs\isactrlsub i\isactrlsub n\isactrlsub v\ {\isacharparenleft}{\kern0pt}self{\isacharparenright}{\kern0pt}\ {\isasymequiv}\isanewline}%
\SNIP{definition:Id-Specsinv-2}{%
\ \ \ \ {\isacharparenleft}{\kern0pt}Namespace\ {\isachardot}{\kern0pt}allInstances{\isacharparenleft}{\kern0pt}{\isacharparenright}{\kern0pt}{\isacharminus}{\kern0pt}{\isachargreater}{\kern0pt}select\isactrlsub S\isactrlsub e\isactrlsub t{\isacharparenleft}{\kern0pt}m{\isacharbar}{\kern0pt}self\ {\isasymsim}\ m{\isacharparenright}{\kern0pt}\isanewline}%
\SNIP{definition:Id-Specsinv-3}{%
\ \ \ \ \ \ {\isacharminus}{\kern0pt}{\isachargreater}{\kern0pt}asSequence\isactrlsub S\isactrlsub e\isactrlsub t{\isacharparenleft}{\kern0pt}{\isacharparenright}{\kern0pt}{\isacharminus}{\kern0pt}{\isachargreater}{\kern0pt}first\isactrlsub S\isactrlsub e\isactrlsub q{\isacharparenleft}{\kern0pt}{\isacharparenright}{\kern0pt}{\isachardot}{\kern0pt}parameters\isanewline}%
\SNIP{definition:Id-Specsinv-4}{%
\ \ \ \ \ \ \ \ {\isacharminus}{\kern0pt}{\isachargreater}{\kern0pt}select\isactrlsub S\isactrlsub e\isactrlsub t{\isacharparenleft}{\kern0pt}c\ {\isacharbar}{\kern0pt}\ c\ {\isachardot}{\kern0pt}name\isactrlsub P\isactrlsub a\isactrlsub r\isactrlsub a\isactrlsub m\isactrlsub e\isactrlsub t\isactrlsub e\isactrlsub r\ {\isasymdoteq}\ {\isasyms}{\isasymp}{\isasyme}{\isasymc}{\isasymi}{\isasymf}{\isasymi}{\isasymc}{\isasyma}{\isasymt}{\isasymi}{\isasymo}{\isasymn}\ {\isasymt}{\isasymy}{\isasymp}{\isasyme}{\isacharparenright}{\kern0pt}\isanewline}%
\SNIP{definition:Id-Specsinv-5}{%
\ \ \ \ \ \ \ \ \ \ {\isacharminus}{\kern0pt}{\isachargreater}{\kern0pt}asSequence\isactrlsub S\isactrlsub e\isactrlsub t{\isacharparenleft}{\kern0pt}{\isacharparenright}{\kern0pt}{\isacharminus}{\kern0pt}{\isachargreater}{\kern0pt}first\isactrlsub S\isactrlsub e\isactrlsub q{\isacharparenleft}{\kern0pt}{\isacharparenright}{\kern0pt}{\isachardot}{\kern0pt}oclAsType{\isacharparenleft}{\kern0pt}StringParameter{\isacharparenright}{\kern0pt}\isanewline}%
\SNIP{definition:Id-Specsinv-6}{%
\ \ \ \ \ \ \ \ \ \ {\isachardot}{\kern0pt}value\isactrlsub S\isactrlsub t\isactrlsub r\isactrlsub i\isactrlsub n\isactrlsub g\isactrlsub P\isactrlsub a\isactrlsub r\isactrlsub a\isactrlsub m\isactrlsub e\isactrlsub t\isactrlsub e\isactrlsub r{\isacharparenright}{\kern0pt}\ {\isasymtriangleq}\ {\isacharparenleft}{\kern0pt}self\ {\isachardot}{\kern0pt}specificationType\isactrlsub B\isactrlsub r\isactrlsub a\isactrlsub k\isactrlsub e\isactrlsub C\isactrlsub o\isactrlsub m\isactrlsub p\isactrlsub o\isactrlsub n\isactrlsub e\isactrlsub n\isactrlsub t{\isacharparenright}{\kern0pt}{\isachardoublequoteclose}}%
\SNIP{subsection:742df1-0}{%
\setisabellecontext{OCL{\isacharunderscore}{\kern0pt}Reactions}%
\isadelimdocument
\endisadelimdocument
\isatagdocument
Brake Component's Corresp. Fitting Positions (6)\isamarkuptrue%
\endisatagdocument
\isadelimdocument
\endisadelimdocument
}%
\SNIP{text:5eef3d-0}{%
\setisabellecontext{OCL{\isacharunderscore}{\kern0pt}Reactions}%

\begin{lstlisting}[language=myOCL, mathescape,
  caption={Article's Listing 10}]
context brakesystem::BrakeComponent
inv: self.select($\sim$).parameters ->
    select(p | p.name = "Fitting Position").value =
        self.Fitting_Position
\end{lstlisting}
\isamarkuptrue%
}%
\SNIP{definition:FittingPosition-String-0}{%
\setisabellecontext{OCL{\isacharunderscore}{\kern0pt}Reactions}%
\isakeywordONE{definition}\isamarkupfalse%
\ FittingPosition{\isacharunderscore}{\kern0pt}String\ {\isacharcolon}{\kern0pt}{\isacharcolon}{\kern0pt}{\isachardoublequoteopen}String{\isachardoublequoteclose}\ {\isacharparenleft}{\kern0pt}{\isacartoucheopen}{\isasymf}{\isasymi}{\isasymt}{\isasymt}{\isasymi}{\isasymn}{\isasymg}\ {\isasymp}{\isasymo}{\isasyms}{\isasymi}{\isasymt}{\isasymi}{\isasymo}{\isasymn}{\isacartoucheclose}{\isacharparenright}{\kern0pt}\ \isakeywordTWO{where}\isanewline}%
\SNIP{definition:FittingPosition-String-1}{%
\ \ {\isachardoublequoteopen}{\isasymf}{\isasymi}{\isasymt}{\isasymt}{\isasymi}{\isasymn}{\isasymg}\ {\isasymp}{\isasymo}{\isasyms}{\isasymi}{\isasymt}{\isasymi}{\isasymo}{\isasymn}\ {\isacharequal}{\kern0pt}\ {\isacharparenleft}{\kern0pt}{\isasymlambda}\ {\isacharunderscore}{\kern0pt}\ {\isachardot}{\kern0pt}\ {\isasymlfloor}{\isasymlfloor}{\isacharprime}{\kern0pt}{\isacharprime}{\kern0pt}fittingPosition{\isacharprime}{\kern0pt}{\isacharprime}{\kern0pt}{\isasymrfloor}{\isasymrfloor}{\isacharparenright}{\kern0pt}{\isachardoublequoteclose}}%
\SNIP{definition:Id-Fittinginv-0}{%
\setisabellecontext{OCL{\isacharunderscore}{\kern0pt}Reactions}%
\isakeywordONE{definition}\isamarkupfalse%
\ Id{\isacharunderscore}{\kern0pt}Fitting\isactrlsub i\isactrlsub n\isactrlsub v\ {\isacharcolon}{\kern0pt}{\isacharcolon}{\kern0pt}\ {\isachardoublequoteopen}BrakeComponent\ {\isasymRightarrow}\ Boolean{\isachardoublequoteclose}\ \isakeywordTWO{where}\isanewline}%
\SNIP{definition:Id-Fittinginv-1}{%
\ \ {\isachardoublequoteopen}Id{\isacharunderscore}{\kern0pt}Fitting\isactrlsub i\isactrlsub n\isactrlsub v\ {\isacharparenleft}{\kern0pt}self{\isacharparenright}{\kern0pt}\ {\isasymequiv}\isanewline}%
\SNIP{definition:Id-Fittinginv-2}{%
\ \ \ \ {\isacharparenleft}{\kern0pt}Namespace\ {\isachardot}{\kern0pt}allInstances{\isacharparenleft}{\kern0pt}{\isacharparenright}{\kern0pt}{\isacharminus}{\kern0pt}{\isachargreater}{\kern0pt}select\isactrlsub S\isactrlsub e\isactrlsub t{\isacharparenleft}{\kern0pt}m{\isacharbar}{\kern0pt}self\ {\isasymsim}\ m{\isacharparenright}{\kern0pt}\isanewline}%
\SNIP{definition:Id-Fittinginv-3}{%
\ \ \ \ \ \ {\isacharminus}{\kern0pt}{\isachargreater}{\kern0pt}asSequence\isactrlsub S\isactrlsub e\isactrlsub t{\isacharparenleft}{\kern0pt}{\isacharparenright}{\kern0pt}{\isacharminus}{\kern0pt}{\isachargreater}{\kern0pt}first\isactrlsub S\isactrlsub e\isactrlsub q{\isacharparenleft}{\kern0pt}{\isacharparenright}{\kern0pt}{\isachardot}{\kern0pt}parameters\isanewline}%
\SNIP{definition:Id-Fittinginv-4}{%
\ \ \ \ \ \ \ \ \ \ {\isacharminus}{\kern0pt}{\isachargreater}{\kern0pt}select\isactrlsub S\isactrlsub e\isactrlsub t{\isacharparenleft}{\kern0pt}c\ {\isacharbar}{\kern0pt}\ c\ {\isachardot}{\kern0pt}name\isactrlsub P\isactrlsub a\isactrlsub r\isactrlsub a\isactrlsub m\isactrlsub e\isactrlsub t\isactrlsub e\isactrlsub r\ {\isasymdoteq}\ {\isasymf}{\isasymi}{\isasymt}{\isasymt}{\isasymi}{\isasymn}{\isasymg}\ {\isasymp}{\isasymo}{\isasyms}{\isasymi}{\isasymt}{\isasymi}{\isasymo}{\isasymn}{\isacharparenright}{\kern0pt}\isanewline}%
\SNIP{definition:Id-Fittinginv-5}{%
\ \ \ \ \ \ \ \ \ \ {\isacharminus}{\kern0pt}{\isachargreater}{\kern0pt}asSequence\isactrlsub S\isactrlsub e\isactrlsub t{\isacharparenleft}{\kern0pt}{\isacharparenright}{\kern0pt}{\isacharminus}{\kern0pt}{\isachargreater}{\kern0pt}first\isactrlsub S\isactrlsub e\isactrlsub q{\isacharparenleft}{\kern0pt}{\isacharparenright}{\kern0pt}{\isachardot}{\kern0pt}oclAsType{\isacharparenleft}{\kern0pt}StringParameter{\isacharparenright}{\kern0pt}\isanewline}%
\SNIP{definition:Id-Fittinginv-6}{%
\ \ \ \ \ \ \ \ \ \ {\isachardot}{\kern0pt}value\isactrlsub S\isactrlsub t\isactrlsub r\isactrlsub i\isactrlsub n\isactrlsub g\isactrlsub P\isactrlsub a\isactrlsub r\isactrlsub a\isactrlsub m\isactrlsub e\isactrlsub t\isactrlsub e\isactrlsub r{\isacharparenright}{\kern0pt}\ {\isasymtriangleq}\ {\isacharparenleft}{\kern0pt}self\ {\isachardot}{\kern0pt}fittingPosition\isactrlsub B\isactrlsub r\isactrlsub a\isactrlsub k\isactrlsub e\isactrlsub C\isactrlsub o\isactrlsub m\isactrlsub p\isactrlsub o\isactrlsub n\isactrlsub e\isactrlsub n\isactrlsub t{\isacharparenright}{\kern0pt}{\isachardoublequoteclose}}%
\SNIP{subsection:12e7a8-0}{%
\setisabellecontext{OCL{\isacharunderscore}{\kern0pt}Reactions}%
\isadelimdocument
\endisadelimdocument
\isatagdocument
Proof Skeletons\isamarkuptrue%
\endisatagdocument
\isadelimdocument
\endisadelimdocument
}%
\SNIP{lemma:corr-cad-modelslemma-0}{%
\setisabellecontext{OCL{\isacharunderscore}{\kern0pt}Reactions}%
\isakeywordONE{lemma}\isamarkupfalse%
\ corr{\isacharunderscore}{\kern0pt}cad{\isacharunderscore}{\kern0pt}models\isactrlsub l\isactrlsub e\isactrlsub m\isactrlsub m\isactrlsub a{\isacharcolon}{\kern0pt}\isanewline}%
\SNIP{lemma:corr-cad-modelslemma-1}{%
\isamarkupcmt{Skeleton for proving the invariant (1) on arbitrary CAD{\isacharunderscore}{\kern0pt}Models%
}\isanewline}%
\SNIP{lemma:corr-cad-modelslemma-2}{%
\ \ \isakeywordTWO{fixes}\ a\ {\isacharcolon}{\kern0pt}{\isacharcolon}{\kern0pt}\ {\isachardoublequoteopen}CAD{\isacharunderscore}{\kern0pt}Model{\isachardoublequoteclose}\isanewline}%
\SNIP{lemma:corr-cad-modelslemma-3}{%
\ \ \isakeywordTWO{shows}\ {\isachardoublequoteopen}{\isasymtau}\ {\isasymTurnstile}\ Corr{\isacharunderscore}{\kern0pt}CAD{\isacharunderscore}{\kern0pt}Models\isactrlsub i\isactrlsub n\isactrlsub v\ a{\isachardoublequoteclose}\isanewline}%
\SNIP{lemma:corr-cad-modelslemma-4}{%
\isadelimproof
\endisadelimproof
\isatagproof
\isakeywordONE{proof}\isamarkupfalse%
\ {\isacharparenleft}{\kern0pt}unfold\ Corr{\isacharunderscore}{\kern0pt}CAD{\isacharunderscore}{\kern0pt}Models\isactrlsub i\isactrlsub n\isactrlsub v{\isacharunderscore}{\kern0pt}def{\isacharparenright}{\kern0pt}%
\endisatagproof
\isanewline}%
\SNIP{lemma:corr-cad-modelslemma-5}{%
\isatagproof
\ \ \isakeywordTHREE{obtain}\isamarkupfalse%
\ ms\ {\isacharcolon}{\kern0pt}{\isacharcolon}{\kern0pt}\ {\isachardoublequoteopen}Namespace\ set{\isachardoublequoteclose}\ \isakeywordTWO{where}%
\endisatagproof
\isanewline}%
\SNIP{lemma:corr-cad-modelslemma-6}{%
\isatagproof
\ \ \ \ {\isachardoublequoteopen}ms\ {\isacharequal}{\kern0pt}\ {\isacharbraceleft}{\kern0pt}x{\isachardot}{\kern0pt}\ {\isacharparenleft}{\kern0pt}{\isasymtau}\ {\isasymTurnstile}\ {\isacharparenleft}{\kern0pt}Namespace\ {\isachardot}{\kern0pt}allInstances{\isacharparenleft}{\kern0pt}{\isacharparenright}{\kern0pt}{\isacharminus}{\kern0pt}{\isachargreater}{\kern0pt}includes\isactrlsub S\isactrlsub e\isactrlsub t{\isacharparenleft}{\kern0pt}x{\isacharparenright}{\kern0pt}{\isacharparenright}{\kern0pt}{\isacharparenright}{\kern0pt}%
\endisatagproof
\isanewline}%
\SNIP{lemma:corr-cad-modelslemma-7}{%
\isatagproof
\ \ \ \ \ \ \ \ \ \ \ \ \ \ \ \ \ \ \ \ {\isasymand}\ {\isacharparenleft}{\kern0pt}{\isasymtau}\ {\isasymTurnstile}\ a\ {\isasymsim}\ x{\isacharparenright}{\kern0pt}{\isacharbraceright}{\kern0pt}{\isachardoublequoteclose}%
\endisatagproof
\isanewline}%
\SNIP{lemma:corr-cad-modelslemma-8}{%
\isatagproof
\ \ \ \ \isakeywordONE{by}\isamarkupfalse%
\ presburger%
\endisatagproof
\isanewline}%
\SNIP{lemma:corr-cad-modelslemma-9}{%
\isatagproof
\ \ \isakeywordONE{with}\isamarkupfalse%
\ {\isasymsigma}{\isacharunderscore}{\kern0pt}def\ \isakeywordONE{have}\isamarkupfalse%
\ {\isachardoublequoteopen}card\ ms\ {\isacharequal}{\kern0pt}\ {\isadigit{1}}{\isachardoublequoteclose}\endisatagproof
\isadelimproof
\endisadelimproof
\isadelimproof
\endisadelimproof
\isanewline}%
\SNIP{lemma:corr-cad-modelslemma-10}{%
\isadelimproof
\ \ \endisadelimproof
\isatagproof
\isakeywordONE{then}\isamarkupfalse%
\ \isakeywordTHREE{obtain}\isamarkupfalse%
\ m\ {\isacharcolon}{\kern0pt}{\isacharcolon}{\kern0pt}\ {\isachardoublequoteopen}Namespace{\isachardoublequoteclose}\ \isakeywordTWO{where}%
\endisatagproof
\isanewline}%
\SNIP{lemma:corr-cad-modelslemma-11}{%
\isatagproof
\ \ \ \ {\isachardoublequoteopen}{\isasymtau}\ {\isasymTurnstile}\ {\isacharparenleft}{\kern0pt}Namespace\ {\isachardot}{\kern0pt}allInstances{\isacharparenleft}{\kern0pt}{\isacharparenright}{\kern0pt}{\isacharminus}{\kern0pt}{\isachargreater}{\kern0pt}select\isactrlsub S\isactrlsub e\isactrlsub t{\isacharparenleft}{\kern0pt}c\ {\isacharbar}{\kern0pt}\ c\ {\isasymsim}\ a{\isacharparenright}{\kern0pt}\ {\isasymdoteq}\ Set{\isacharbraceleft}{\kern0pt}m{\isacharbraceright}{\kern0pt}{\isacharparenright}{\kern0pt}{\isachardoublequoteclose}%
\endisatagproof
\isanewline}%
\SNIP{lemma:corr-cad-modelslemma-12}{%
\isatagproof
\ \ \ \ \isakeywordONE{unfolding}\isamarkupfalse%
\ UML{\isacharunderscore}{\kern0pt}Set{\isachardot}{\kern0pt}OclSelect{\isacharunderscore}{\kern0pt}def\endisatagproof
\isadelimproof
\endisadelimproof
\isadelimproof
\endisadelimproof
\isanewline}%
\SNIP{lemma:corr-cad-modelslemma-13}{%
\isadelimproof
\ \ \endisadelimproof
\isatagproof
\isakeywordONE{moreover}\isamarkupfalse%
\ \isakeywordONE{with}\isamarkupfalse%
\ {\isacartoucheopen}card\ ms\ {\isacharequal}{\kern0pt}\ {\isadigit{1}}{\isacartoucheclose}\ \isakeywordONE{have}\isamarkupfalse%
\ {\isachardoublequoteopen}{\isasymtau}\ {\isasymTurnstile}\ {\isacharparenleft}{\kern0pt}Set{\isacharbraceleft}{\kern0pt}m{\isacharbraceright}{\kern0pt}{\isacharminus}{\kern0pt}{\isachargreater}{\kern0pt}size\isactrlsub S\isactrlsub e\isactrlsub t{\isacharparenleft}{\kern0pt}{\isacharparenright}{\kern0pt}\ {\isasymtriangleq}\ {\isasymone}{\isacharparenright}{\kern0pt}{\isachardoublequoteclose}\endisatagproof
\isadelimproof
\endisadelimproof
\isadelimproof
\endisadelimproof
\isanewline}%
\SNIP{lemma:corr-cad-modelslemma-14}{%
\isadelimproof
\ \ \endisadelimproof
\isatagproof
\isakeywordONE{ultimately}\isamarkupfalse%
\ \isakeywordTHREE{show}\isamarkupfalse%
\endisatagproof
\isanewline}%
\SNIP{lemma:corr-cad-modelslemma-15}{%
\isatagproof
\ \ \ {\isachardoublequoteopen}{\isasymtau}\ {\isasymTurnstile}\ {\isacharparenleft}{\kern0pt}Namespace\ {\isachardot}{\kern0pt}allInstances{\isacharparenleft}{\kern0pt}{\isacharparenright}{\kern0pt}{\isacharminus}{\kern0pt}{\isachargreater}{\kern0pt}select\isactrlsub S\isactrlsub e\isactrlsub t{\isacharparenleft}{\kern0pt}m\ {\isacharbar}{\kern0pt}\ a\ {\isasymsim}\ m{\isacharparenright}{\kern0pt}{\isacharminus}{\kern0pt}{\isachargreater}{\kern0pt}size\isactrlsub S\isactrlsub e\isactrlsub t{\isacharparenleft}{\kern0pt}{\isacharparenright}{\kern0pt}\ {\isasymtriangleq}\ {\isasymone}{\isacharparenright}{\kern0pt}{\isachardoublequoteclose}%
\endisatagproof
\isanewline}%
\SNIP{lemma:corr-cad-modelslemma-16}{%
\isatagproof
\ \ \ \ \isakeywordONE{using}\isamarkupfalse%
\ UML{\isacharunderscore}{\kern0pt}Set{\isachardot}{\kern0pt}cp{\isacharunderscore}{\kern0pt}OclSize\endisatagproof
\isadelimproof
\endisadelimproof
\isadelimproof
\endisadelimproof
\isatagproof
\isakeywordONE{qed}\isamarkupfalse%
\endisatagproof
\isadelimproof
\endisadelimproof
}%
\SNIP{lemma:id-idslemma-0}{%
\setisabellecontext{OCL{\isacharunderscore}{\kern0pt}Reactions}%
\isakeywordONE{lemma}\isamarkupfalse%
\ id{\isacharunderscore}{\kern0pt}ids\isactrlsub l\isactrlsub e\isactrlsub m\isactrlsub m\isactrlsub a{\isacharcolon}{\kern0pt}\isanewline}%
\SNIP{lemma:id-idslemma-1}{%
\isamarkupcmt{Skeleton for proving the invariant (3) on arbitrary BrakeComponents%
}\isanewline}%
\SNIP{lemma:id-idslemma-2}{%
\ \ \isakeywordTWO{fixes}\ a\ {\isacharcolon}{\kern0pt}{\isacharcolon}{\kern0pt}\ {\isachardoublequoteopen}BrakeComponent{\isachardoublequoteclose}\isanewline}%
\SNIP{lemma:id-idslemma-3}{%
\ \ \isakeywordTWO{shows}\ {\isachardoublequoteopen}{\isasymtau}\ {\isasymTurnstile}\ Id{\isacharunderscore}{\kern0pt}IDs\isactrlsub i\isactrlsub n\isactrlsub v\ a{\isachardoublequoteclose}\isanewline}%
\SNIP{lemma:id-idslemma-4}{%
\isadelimproof
\endisadelimproof
\isatagproof
\isakeywordONE{proof}\isamarkupfalse%
\ {\isacharparenleft}{\kern0pt}unfold\ Id{\isacharunderscore}{\kern0pt}IDs\isactrlsub i\isactrlsub n\isactrlsub v{\isacharunderscore}{\kern0pt}def{\isacharparenright}{\kern0pt}%
\endisatagproof
\isanewline}%
\SNIP{lemma:id-idslemma-5}{%
\isatagproof
\ \ \isakeywordONE{have}\isamarkupfalse%
\ single{\isacharcolon}{\kern0pt}%
\endisatagproof
\isanewline}%
\SNIP{lemma:id-idslemma-6}{%
\isatagproof
\ \ \ \ {\isachardoublequoteopen}{\isasymtau}\ {\isasymTurnstile}\ {\isacharparenleft}{\kern0pt}Namespace\ {\isachardot}{\kern0pt}allInstances{\isacharparenleft}{\kern0pt}{\isacharparenright}{\kern0pt}{\isacharminus}{\kern0pt}{\isachargreater}{\kern0pt}select\isactrlsub S\isactrlsub e\isactrlsub t{\isacharparenleft}{\kern0pt}m\ {\isacharbar}{\kern0pt}\ a\ {\isasymsim}\ m{\isacharparenright}{\kern0pt}{\isacharminus}{\kern0pt}{\isachargreater}{\kern0pt}size\isactrlsub S\isactrlsub e\isactrlsub t{\isacharparenleft}{\kern0pt}{\isacharparenright}{\kern0pt}\ {\isasymtriangleq}\ {\isasymone}{\isacharparenright}{\kern0pt}{\isachardoublequoteclose}%
\endisatagproof
\isanewline}%
\SNIP{lemma:id-idslemma-7}{%
\isatagproof
\ \ \isakeywordONE{proof}\isamarkupfalse%
\ {\isacharminus}{\kern0pt}%
\endisatagproof
\isanewline}%
\SNIP{lemma:id-idslemma-8}{%
\isatagproof
\ \ \ \ \isakeywordTHREE{obtain}\isamarkupfalse%
\ ms\ {\isacharcolon}{\kern0pt}{\isacharcolon}{\kern0pt}\ {\isachardoublequoteopen}Namespace\ set{\isachardoublequoteclose}\ \isakeywordTWO{where}\ {\isachardoublequoteopen}ms\ {\isacharequal}{\kern0pt}%
\endisatagproof
\isanewline}%
\SNIP{lemma:id-idslemma-9}{%
\isatagproof
\ \ \ \ \ \ {\isacharbraceleft}{\kern0pt}x{\isachardot}{\kern0pt}\ {\isacharparenleft}{\kern0pt}{\isasymtau}\ {\isasymTurnstile}\ {\isacharparenleft}{\kern0pt}Namespace\ {\isachardot}{\kern0pt}allInstances{\isacharparenleft}{\kern0pt}{\isacharparenright}{\kern0pt}{\isacharminus}{\kern0pt}{\isachargreater}{\kern0pt}includes\isactrlsub S\isactrlsub e\isactrlsub t{\isacharparenleft}{\kern0pt}x{\isacharparenright}{\kern0pt}{\isacharparenright}{\kern0pt}{\isacharparenright}{\kern0pt}%
\endisatagproof
\isanewline}%
\SNIP{lemma:id-idslemma-10}{%
\isatagproof
\ \ \ \ \ \ \ \ \ \ \ \ \ \ \ \ \ {\isasymand}\ {\isacharparenleft}{\kern0pt}{\isasymtau}\ {\isasymTurnstile}\ a\ {\isasymsim}\ x{\isacharparenright}{\kern0pt}{\isacharbraceright}{\kern0pt}{\isachardoublequoteclose}%
\endisatagproof
\isanewline}%
\SNIP{lemma:id-idslemma-11}{%
\isatagproof
\ \ \ \ \ \ \isakeywordONE{by}\isamarkupfalse%
\ presburger%
\endisatagproof
\isanewline}%
\SNIP{lemma:id-idslemma-12}{%
\isatagproof
\ \ \ \ \isakeywordONE{with}\isamarkupfalse%
\ {\isasymsigma}{\isacharunderscore}{\kern0pt}def\ \isakeywordONE{have}\isamarkupfalse%
\ {\isachardoublequoteopen}card\ ms\ {\isacharequal}{\kern0pt}\ {\isadigit{1}}{\isachardoublequoteclose}\endisatagproof
\isadelimproof
\endisadelimproof
\isadelimproof
\endisadelimproof
\isanewline}%
\SNIP{lemma:id-idslemma-13}{%
\isadelimproof
\ \ \ \ \endisadelimproof
\isatagproof
\isakeywordONE{then}\isamarkupfalse%
\ \isakeywordTHREE{obtain}\isamarkupfalse%
\ m\ {\isacharcolon}{\kern0pt}{\isacharcolon}{\kern0pt}\ {\isachardoublequoteopen}Namespace{\isachardoublequoteclose}\ \isakeywordTWO{where}%
\endisatagproof
\isanewline}%
\SNIP{lemma:id-idslemma-14}{%
\isatagproof
\ \ \ \ \ \ {\isachardoublequoteopen}{\isasymtau}\ {\isasymTurnstile}\ {\isacharparenleft}{\kern0pt}Namespace\ {\isachardot}{\kern0pt}allInstances{\isacharparenleft}{\kern0pt}{\isacharparenright}{\kern0pt}{\isacharminus}{\kern0pt}{\isachargreater}{\kern0pt}select\isactrlsub S\isactrlsub e\isactrlsub t{\isacharparenleft}{\kern0pt}c\ {\isacharbar}{\kern0pt}\ c\ {\isasymsim}\ a{\isacharparenright}{\kern0pt}\ {\isasymdoteq}\ Set{\isacharbraceleft}{\kern0pt}m{\isacharbraceright}{\kern0pt}{\isacharparenright}{\kern0pt}{\isachardoublequoteclose}%
\endisatagproof
\isanewline}%
\SNIP{lemma:id-idslemma-15}{%
\isatagproof
\ \ \ \ \ \ \isakeywordONE{unfolding}\isamarkupfalse%
\ UML{\isacharunderscore}{\kern0pt}Set{\isachardot}{\kern0pt}OclSelect{\isacharunderscore}{\kern0pt}def\endisatagproof
\isadelimproof
\endisadelimproof
\isadelimproof
\endisadelimproof
\isanewline}%
\SNIP{lemma:id-idslemma-16}{%
\isadelimproof
\ \ \ \ \endisadelimproof
\isatagproof
\isakeywordONE{moreover}\isamarkupfalse%
\ \isakeywordONE{with}\isamarkupfalse%
\ {\isacartoucheopen}card\ ms\ {\isacharequal}{\kern0pt}\ {\isadigit{1}}{\isacartoucheclose}%
\endisatagproof
\isanewline}%
\SNIP{lemma:id-idslemma-17}{%
\isatagproof
\ \ \ \ \isakeywordONE{have}\isamarkupfalse%
\ {\isachardoublequoteopen}{\isasymtau}\ {\isasymTurnstile}\ {\isacharparenleft}{\kern0pt}Set{\isacharbraceleft}{\kern0pt}m{\isacharbraceright}{\kern0pt}{\isacharminus}{\kern0pt}{\isachargreater}{\kern0pt}size\isactrlsub S\isactrlsub e\isactrlsub t{\isacharparenleft}{\kern0pt}{\isacharparenright}{\kern0pt}\ {\isasymtriangleq}\ {\isasymone}{\isacharparenright}{\kern0pt}{\isachardoublequoteclose}\endisatagproof
\isadelimproof
\endisadelimproof
\isadelimproof
\endisadelimproof
\isanewline}%
\SNIP{lemma:id-idslemma-18}{%
\isadelimproof
\ \ \ \ \endisadelimproof
\isatagproof
\isakeywordONE{ultimately}\isamarkupfalse%
\ \isakeywordTHREE{show}\isamarkupfalse%
\endisatagproof
\isanewline}%
\SNIP{lemma:id-idslemma-19}{%
\isatagproof
\ \ \ \ \ {\isachardoublequoteopen}{\isasymtau}\ {\isasymTurnstile}\ {\isacharparenleft}{\kern0pt}Namespace\ {\isachardot}{\kern0pt}allInstances{\isacharparenleft}{\kern0pt}{\isacharparenright}{\kern0pt}{\isacharminus}{\kern0pt}{\isachargreater}{\kern0pt}select\isactrlsub S\isactrlsub e\isactrlsub t{\isacharparenleft}{\kern0pt}m\ {\isacharbar}{\kern0pt}\ a\ {\isasymsim}\ m{\isacharparenright}{\kern0pt}{\isacharminus}{\kern0pt}{\isachargreater}{\kern0pt}size\isactrlsub S\isactrlsub e\isactrlsub t{\isacharparenleft}{\kern0pt}{\isacharparenright}{\kern0pt}\ {\isasymtriangleq}\ {\isasymone}{\isacharparenright}{\kern0pt}{\isachardoublequoteclose}%
\endisatagproof
\isanewline}%
\SNIP{lemma:id-idslemma-20}{%
\isatagproof
\ \ \ \ \ \ \isakeywordONE{using}\isamarkupfalse%
\ UML{\isacharunderscore}{\kern0pt}Set{\isachardot}{\kern0pt}cp{\isacharunderscore}{\kern0pt}OclSize\endisatagproof
\isadelimproof
\endisadelimproof
\isadelimproof
\endisadelimproof
\isanewline}%
\SNIP{lemma:id-idslemma-21}{%
\isadelimproof
\ \ \endisadelimproof
\isatagproof
\isakeywordONE{qed}\isamarkupfalse%
\endisatagproof
\isanewline}%
\SNIP{lemma:id-idslemma-22}{%
\isatagproof
\ \ \isakeywordONE{moreover}\isamarkupfalse%
\ \isakeywordONE{have}\isamarkupfalse%
\ {\isachardoublequoteopen}{\isasymtau}\ {\isasymTurnstile}\ {\isacharparenleft}{\kern0pt}Namespace\ {\isachardot}{\kern0pt}allInstances{\isacharparenleft}{\kern0pt}{\isacharparenright}{\kern0pt}{\isacharminus}{\kern0pt}{\isachargreater}{\kern0pt}select\isactrlsub S\isactrlsub e\isactrlsub t{\isacharparenleft}{\kern0pt}m{\isacharbar}{\kern0pt}a\ {\isasymsim}\ m{\isacharparenright}{\kern0pt}%
\endisatagproof
\isanewline}%
\SNIP{lemma:id-idslemma-23}{%
\isatagproof
\ \ \ \ \ \ {\isacharminus}{\kern0pt}{\isachargreater}{\kern0pt}asSequence\isactrlsub S\isactrlsub e\isactrlsub t{\isacharparenleft}{\kern0pt}{\isacharparenright}{\kern0pt}{\isacharminus}{\kern0pt}{\isachargreater}{\kern0pt}first\isactrlsub S\isactrlsub e\isactrlsub q{\isacharparenleft}{\kern0pt}{\isacharparenright}{\kern0pt}{\isachardot}{\kern0pt}id\isactrlsub N\isactrlsub a\isactrlsub m\isactrlsub e\isactrlsub s\isactrlsub p\isactrlsub a\isactrlsub c\isactrlsub e\ {\isasymtriangleq}\ {\isacharparenleft}{\kern0pt}a\ {\isachardot}{\kern0pt}id\isactrlsub B\isactrlsub r\isactrlsub a\isactrlsub k\isactrlsub e\isactrlsub C\isactrlsub o\isactrlsub m\isactrlsub p\isactrlsub o\isactrlsub n\isactrlsub e\isactrlsub n\isactrlsub t{\isacharparenright}{\kern0pt}{\isacharparenright}{\kern0pt}{\isachardoublequoteclose}%
\endisatagproof
\isanewline}%
\SNIP{lemma:id-idslemma-24}{%
\isatagproof
\ \ \isakeywordONE{proof}\isamarkupfalse%
\ {\isacharminus}{\kern0pt}%
\endisatagproof
\isanewline}%
\SNIP{lemma:id-idslemma-25}{%
\isatagproof
\ \ \ \ \isakeywordONE{from}\isamarkupfalse%
\ single\ \isakeywordTHREE{obtain}\isamarkupfalse%
\ m\ {\isacharcolon}{\kern0pt}{\isacharcolon}{\kern0pt}\ {\isachardoublequoteopen}Namespace{\isachardoublequoteclose}\ \isakeywordTWO{where}%
\endisatagproof
\isanewline}%
\SNIP{lemma:id-idslemma-26}{%
\isatagproof
\ \ \ \ \ \ {\isachardoublequoteopen}{\isasymtau}\ {\isasymTurnstile}\ {\isacharparenleft}{\kern0pt}Namespace\ {\isachardot}{\kern0pt}allInstances{\isacharparenleft}{\kern0pt}{\isacharparenright}{\kern0pt}{\isacharminus}{\kern0pt}{\isachargreater}{\kern0pt}select\isactrlsub S\isactrlsub e\isactrlsub t{\isacharparenleft}{\kern0pt}m\ {\isacharbar}{\kern0pt}\ a\ {\isasymsim}\ m{\isacharparenright}{\kern0pt}\ {\isasymtriangleq}\ Set{\isacharbraceleft}{\kern0pt}m{\isacharbraceright}{\kern0pt}{\isacharparenright}{\kern0pt}{\isachardoublequoteclose}\endisatagproof
\isadelimproof
\endisadelimproof
\isadelimproof
\endisadelimproof
\isanewline}%
\SNIP{lemma:id-idslemma-27}{%
\isadelimproof
\ \ \ \ \endisadelimproof
\isatagproof
\isakeywordONE{moreover}\isamarkupfalse%
\ \isakeywordONE{have}\isamarkupfalse%
\ {\isachardoublequoteopen}{\isasymtau}\ {\isasymTurnstile}\ {\isacharparenleft}{\kern0pt}m\ {\isachardot}{\kern0pt}id\isactrlsub N\isactrlsub a\isactrlsub m\isactrlsub e\isactrlsub s\isactrlsub p\isactrlsub a\isactrlsub c\isactrlsub e\ {\isasymtriangleq}\ {\isacharparenleft}{\kern0pt}a\ {\isachardot}{\kern0pt}id\isactrlsub B\isactrlsub r\isactrlsub a\isactrlsub k\isactrlsub e\isactrlsub C\isactrlsub o\isactrlsub m\isactrlsub p\isactrlsub o\isactrlsub n\isactrlsub e\isactrlsub n\isactrlsub t{\isacharparenright}{\kern0pt}{\isacharparenright}{\kern0pt}{\isachardoublequoteclose}\endisatagproof
\isadelimproof
\endisadelimproof
\isadelimproof
\endisadelimproof
\isanewline}%
\SNIP{lemma:id-idslemma-28}{%
\isadelimproof
\ \ \ \ \endisadelimproof
\isatagproof
\isakeywordONE{ultimately}\isamarkupfalse%
\ \isakeywordTHREE{show}\isamarkupfalse%
\endisatagproof
\isanewline}%
\SNIP{lemma:id-idslemma-29}{%
\isatagproof
\ \ \ \ \ \ {\isachardoublequoteopen}{\isasymtau}\ {\isasymTurnstile}\ {\isacharparenleft}{\kern0pt}Namespace\ {\isachardot}{\kern0pt}allInstances{\isacharparenleft}{\kern0pt}{\isacharparenright}{\kern0pt}{\isacharminus}{\kern0pt}{\isachargreater}{\kern0pt}select\isactrlsub S\isactrlsub e\isactrlsub t{\isacharparenleft}{\kern0pt}m\ {\isacharbar}{\kern0pt}\ a\ {\isasymsim}\ m{\isacharparenright}{\kern0pt}{\isacharminus}{\kern0pt}{\isachargreater}{\kern0pt}asSequence\isactrlsub S\isactrlsub e\isactrlsub t{\isacharparenleft}{\kern0pt}{\isacharparenright}{\kern0pt}%
\endisatagproof
\isanewline}%
\SNIP{lemma:id-idslemma-30}{%
\isatagproof
\ \ \ \ \ \ \ \ \ \ \ \ \ \ {\isacharminus}{\kern0pt}{\isachargreater}{\kern0pt}first\isactrlsub S\isactrlsub e\isactrlsub q{\isacharparenleft}{\kern0pt}{\isacharparenright}{\kern0pt}{\isachardot}{\kern0pt}id\isactrlsub N\isactrlsub a\isactrlsub m\isactrlsub e\isactrlsub s\isactrlsub p\isactrlsub a\isactrlsub c\isactrlsub e\ {\isasymtriangleq}\ {\isacharparenleft}{\kern0pt}a\ {\isachardot}{\kern0pt}id\isactrlsub B\isactrlsub r\isactrlsub a\isactrlsub k\isactrlsub e\isactrlsub C\isactrlsub o\isactrlsub m\isactrlsub p\isactrlsub o\isactrlsub n\isactrlsub e\isactrlsub n\isactrlsub t{\isacharparenright}{\kern0pt}{\isacharparenright}{\kern0pt}{\isachardoublequoteclose}\endisatagproof
\isadelimproof
\endisadelimproof
\isadelimproof
\endisadelimproof
\isanewline}%
\SNIP{lemma:id-idslemma-31}{%
\isadelimproof
\ \ \endisadelimproof
\isatagproof
\isakeywordONE{qed}\isamarkupfalse%
\endisatagproof
\isanewline}%
\SNIP{lemma:id-idslemma-32}{%
\isatagproof
\ \ \isakeywordTHREE{thus}\isamarkupfalse%
\ {\isachardoublequoteopen}{\isasymtau}\ {\isasymTurnstile}\ {\isacharparenleft}{\kern0pt}Namespace\ {\isachardot}{\kern0pt}allInstances{\isacharparenleft}{\kern0pt}{\isacharparenright}{\kern0pt}{\isacharminus}{\kern0pt}{\isachargreater}{\kern0pt}select\isactrlsub S\isactrlsub e\isactrlsub t{\isacharparenleft}{\kern0pt}m\ {\isacharbar}{\kern0pt}\ a\ {\isasymsim}\ m{\isacharparenright}{\kern0pt}{\isacharminus}{\kern0pt}{\isachargreater}{\kern0pt}size\isactrlsub S\isactrlsub e\isactrlsub t{\isacharparenleft}{\kern0pt}{\isacharparenright}{\kern0pt}\ {\isasymtriangleq}\ {\isasymone}%
\endisatagproof
\isanewline}%
\SNIP{lemma:id-idslemma-33}{%
\isatagproof
\ \ \ \ \ \ \ \ \ \ and\ {\isacharparenleft}{\kern0pt}Namespace\ {\isachardot}{\kern0pt}allInstances{\isacharparenleft}{\kern0pt}{\isacharparenright}{\kern0pt}{\isacharminus}{\kern0pt}{\isachargreater}{\kern0pt}select\isactrlsub S\isactrlsub e\isactrlsub t{\isacharparenleft}{\kern0pt}m{\isacharbar}{\kern0pt}a\ {\isasymsim}\ m{\isacharparenright}{\kern0pt}%
\endisatagproof
\isanewline}%
\SNIP{lemma:id-idslemma-34}{%
\isatagproof
\ \ \ \ \ \ \ \ \ \ \ \ \ \ {\isacharminus}{\kern0pt}{\isachargreater}{\kern0pt}asSequence\isactrlsub S\isactrlsub e\isactrlsub t{\isacharparenleft}{\kern0pt}{\isacharparenright}{\kern0pt}{\isacharminus}{\kern0pt}{\isachargreater}{\kern0pt}first\isactrlsub S\isactrlsub e\isactrlsub q{\isacharparenleft}{\kern0pt}{\isacharparenright}{\kern0pt}%
\endisatagproof
\isanewline}%
\SNIP{lemma:id-idslemma-35}{%
\isatagproof
\ \ \ \ \ \ \ \ \ \ \ \ {\isachardot}{\kern0pt}id\isactrlsub N\isactrlsub a\isactrlsub m\isactrlsub e\isactrlsub s\isactrlsub p\isactrlsub a\isactrlsub c\isactrlsub e\ {\isasymtriangleq}\ {\isacharparenleft}{\kern0pt}a\ {\isachardot}{\kern0pt}id\isactrlsub B\isactrlsub r\isactrlsub a\isactrlsub k\isactrlsub e\isactrlsub C\isactrlsub o\isactrlsub m\isactrlsub p\isactrlsub o\isactrlsub n\isactrlsub e\isactrlsub n\isactrlsub t{\isacharparenright}{\kern0pt}{\isacharparenright}{\kern0pt}{\isacharparenright}{\kern0pt}{\isachardoublequoteclose}\endisatagproof
\isadelimproof
\endisadelimproof
\isadelimproof
\endisadelimproof
\isatagproof
\isakeywordONE{qed}\isamarkupfalse%
\endisatagproof
\isadelimproof
\endisadelimproof
}%
\SNIP{lemma:corr-idslemma-0}{%
\setisabellecontext{OCL{\isacharunderscore}{\kern0pt}Reactions}%
\isakeywordONE{lemma}\isamarkupfalse%
\ corr{\isacharunderscore}{\kern0pt}ids\isactrlsub l\isactrlsub e\isactrlsub m\isactrlsub m\isactrlsub a{\isacharcolon}{\kern0pt}\isanewline}%
\SNIP{lemma:corr-idslemma-1}{%
\isamarkupcmt{Skeleton for proving the invariant (3) on arbitrary BrakeComponents%
}\isanewline}%
\SNIP{lemma:corr-idslemma-2}{%
\ \ \isakeywordTWO{fixes}\ a\ {\isacharcolon}{\kern0pt}{\isacharcolon}{\kern0pt}\ {\isachardoublequoteopen}BrakeComponent{\isachardoublequoteclose}\isanewline}%
\SNIP{lemma:corr-idslemma-3}{%
\ \ \isakeywordTWO{shows}\ {\isachardoublequoteopen}{\isasymtau}\ {\isasymTurnstile}\ Corr{\isacharunderscore}{\kern0pt}IDs\isactrlsub i\isactrlsub n\isactrlsub v\ a{\isachardoublequoteclose}\isanewline}%
\SNIP{lemma:corr-idslemma-4}{%
\isadelimproof
\endisadelimproof
\isatagproof
\isakeywordONE{proof}\isamarkupfalse%
\ {\isacharparenleft}{\kern0pt}unfold\ Corr{\isacharunderscore}{\kern0pt}IDs\isactrlsub i\isactrlsub n\isactrlsub v{\isacharunderscore}{\kern0pt}def{\isacharparenright}{\kern0pt}%
\endisatagproof
\isanewline}%
\SNIP{lemma:corr-idslemma-5}{%
\isatagproof
\ \ \isakeywordONE{from}\isamarkupfalse%
\ id{\isacharunderscore}{\kern0pt}ids\isactrlsub l\isactrlsub e\isactrlsub m\isactrlsub m\isactrlsub a\ foundation{\isadigit{1}}{\isadigit{0}}{\isacharprime}{\kern0pt}%
\endisatagproof
\isanewline}%
\SNIP{lemma:corr-idslemma-6}{%
\isatagproof
\ \ \isakeywordONE{have}\isamarkupfalse%
\ {\isachardoublequoteopen}{\isasymtau}\ {\isasymTurnstile}\ {\isacharparenleft}{\kern0pt}Namespace\ {\isachardot}{\kern0pt}allInstances{\isacharparenleft}{\kern0pt}{\isacharparenright}{\kern0pt}{\isacharminus}{\kern0pt}{\isachargreater}{\kern0pt}select\isactrlsub S\isactrlsub e\isactrlsub t{\isacharparenleft}{\kern0pt}m{\isacharbar}{\kern0pt}a\ {\isasymsim}\ m{\isacharparenright}{\kern0pt}{\isacharminus}{\kern0pt}{\isachargreater}{\kern0pt}size\isactrlsub S\isactrlsub e\isactrlsub t{\isacharparenleft}{\kern0pt}{\isacharparenright}{\kern0pt}\ {\isasymtriangleq}\ {\isasymone}{\isacharparenright}{\kern0pt}{\isachardoublequoteclose}%
\endisatagproof
\isanewline}%
\SNIP{lemma:corr-idslemma-7}{%
\isatagproof
\ \ \ \ \isakeywordONE{unfolding}\isamarkupfalse%
\ Id{\isacharunderscore}{\kern0pt}IDs\isactrlsub i\isactrlsub n\isactrlsub v{\isacharunderscore}{\kern0pt}def%
\endisatagproof
\isanewline}%
\SNIP{lemma:corr-idslemma-8}{%
\isatagproof
\ \ \ \ \isakeywordONE{by}\isamarkupfalse%
\ metis%
\endisatagproof
\isanewline}%
\SNIP{lemma:corr-idslemma-9}{%
\isatagproof
\ \ \isakeywordONE{then}\isamarkupfalse%
\ \isakeywordTHREE{obtain}\isamarkupfalse%
\ m\ {\isacharcolon}{\kern0pt}{\isacharcolon}{\kern0pt}\ {\isachardoublequoteopen}Namespace{\isachardoublequoteclose}\ \isakeywordTWO{where}%
\endisatagproof
\isanewline}%
\SNIP{lemma:corr-idslemma-10}{%
\isatagproof
\ \ \ \ {\isachardoublequoteopen}{\isasymtau}\ {\isasymTurnstile}\ {\isacharparenleft}{\kern0pt}Namespace\ {\isachardot}{\kern0pt}allInstances{\isacharparenleft}{\kern0pt}{\isacharparenright}{\kern0pt}{\isacharminus}{\kern0pt}{\isachargreater}{\kern0pt}select\isactrlsub S\isactrlsub e\isactrlsub t{\isacharparenleft}{\kern0pt}m\ {\isacharbar}{\kern0pt}\ a\ {\isasymsim}\ m{\isacharparenright}{\kern0pt}\ {\isasymtriangleq}\ Set{\isacharbraceleft}{\kern0pt}m{\isacharbraceright}{\kern0pt}{\isacharparenright}{\kern0pt}{\isachardoublequoteclose}\endisatagproof
\isadelimproof
\endisadelimproof
\isadelimproof
\endisadelimproof
\isanewline}%
\SNIP{lemma:corr-idslemma-11}{%
\isadelimproof
\ \ \endisadelimproof
\isatagproof
\isakeywordONE{hence}\isamarkupfalse%
\ {\isachardoublequoteopen}{\isasymtau}\ {\isasymTurnstile}\ {\isacharparenleft}{\kern0pt}Namespace\ {\isachardot}{\kern0pt}allInstances{\isacharparenleft}{\kern0pt}{\isacharparenright}{\kern0pt}{\isacharminus}{\kern0pt}{\isachargreater}{\kern0pt}select\isactrlsub S\isactrlsub e\isactrlsub t{\isacharparenleft}{\kern0pt}m\ {\isacharbar}{\kern0pt}\ a\ {\isasymsim}\ m{\isacharparenright}{\kern0pt}%
\endisatagproof
\isanewline}%
\SNIP{lemma:corr-idslemma-12}{%
\isatagproof
\ \ \ \ \ \ \ \ \ \ \ \ \ \ \ \ {\isacharminus}{\kern0pt}{\isachargreater}{\kern0pt}asSequence\isactrlsub S\isactrlsub e\isactrlsub t{\isacharparenleft}{\kern0pt}{\isacharparenright}{\kern0pt}{\isacharminus}{\kern0pt}{\isachargreater}{\kern0pt}first\isactrlsub S\isactrlsub e\isactrlsub q{\isacharparenleft}{\kern0pt}{\isacharparenright}{\kern0pt}\ {\isasymtriangleq}\ m{\isacharparenright}{\kern0pt}{\isachardoublequoteclose}\endisatagproof
\isadelimproof
\endisadelimproof
\isadelimproof
\endisadelimproof
\isanewline}%
\SNIP{lemma:corr-idslemma-13}{%
\isadelimproof
\ \ \endisadelimproof
\isatagproof
\isakeywordONE{have}\isamarkupfalse%
\ {\isachardoublequoteopen}{\isasymtau}\ {\isasymTurnstile}\ {\isacharparenleft}{\kern0pt}m\ {\isachardot}{\kern0pt}id\isactrlsub N\isactrlsub a\isactrlsub m\isactrlsub e\isactrlsub s\isactrlsub p\isactrlsub a\isactrlsub c\isactrlsub e\ {\isasymtriangleq}\ {\isacharparenleft}{\kern0pt}a\ {\isachardot}{\kern0pt}id\isactrlsub B\isactrlsub r\isactrlsub a\isactrlsub k\isactrlsub e\isactrlsub C\isactrlsub o\isactrlsub m\isactrlsub p\isactrlsub o\isactrlsub n\isactrlsub e\isactrlsub n\isactrlsub t{\isacharparenright}{\kern0pt}{\isacharparenright}{\kern0pt}{\isachardoublequoteclose}\endisatagproof
\isadelimproof
\endisadelimproof
\isadelimproof
\endisadelimproof
\isanewline}%
\SNIP{lemma:corr-idslemma-14}{%
\isadelimproof
\ \ \endisadelimproof
\isatagproof
\isakeywordTHREE{show}\isamarkupfalse%
\endisatagproof
\isanewline}%
\SNIP{lemma:corr-idslemma-15}{%
\isatagproof
\ \ \ {\isachardoublequoteopen}{\isasymtau}\ {\isasymTurnstile}\ {\isacharparenleft}{\kern0pt}Namespace\ {\isachardot}{\kern0pt}allInstances{\isacharparenleft}{\kern0pt}{\isacharparenright}{\kern0pt}{\isacharminus}{\kern0pt}{\isachargreater}{\kern0pt}select\isactrlsub S\isactrlsub e\isactrlsub t{\isacharparenleft}{\kern0pt}m\ {\isacharbar}{\kern0pt}\ a\ {\isasymsim}\ m{\isacharparenright}{\kern0pt}%
\endisatagproof
\isanewline}%
\SNIP{lemma:corr-idslemma-16}{%
\isatagproof
\ \ \ \ \ \ \ \ \ \ {\isacharminus}{\kern0pt}{\isachargreater}{\kern0pt}asSequence\isactrlsub S\isactrlsub e\isactrlsub t{\isacharparenleft}{\kern0pt}{\isacharparenright}{\kern0pt}{\isacharminus}{\kern0pt}{\isachargreater}{\kern0pt}first\isactrlsub S\isactrlsub e\isactrlsub q{\isacharparenleft}{\kern0pt}{\isacharparenright}{\kern0pt}{\isachardot}{\kern0pt}id\isactrlsub N\isactrlsub a\isactrlsub m\isactrlsub e\isactrlsub s\isactrlsub p\isactrlsub a\isactrlsub c\isactrlsub e%
\endisatagproof
\isanewline}%
\SNIP{lemma:corr-idslemma-17}{%
\isatagproof
\ \ \ \ \ \ \ \ {\isasymtriangleq}\ {\isacharparenleft}{\kern0pt}a\ {\isachardot}{\kern0pt}id\isactrlsub B\isactrlsub r\isactrlsub a\isactrlsub k\isactrlsub e\isactrlsub C\isactrlsub o\isactrlsub m\isactrlsub p\isactrlsub o\isactrlsub n\isactrlsub e\isactrlsub n\isactrlsub t{\isacharparenright}{\kern0pt}{\isacharparenright}{\kern0pt}{\isachardoublequoteclose}\endisatagproof
\isadelimproof
\endisadelimproof
\isadelimproof
\endisadelimproof
\isatagproof
\isakeywordONE{qed}\isamarkupfalse%
\endisatagproof
\isadelimproof
\endisadelimproof
}%
\SNIP{lemma:id-oemslemma-0}{%
\setisabellecontext{OCL{\isacharunderscore}{\kern0pt}Reactions}%
\isakeywordONE{lemma}\isamarkupfalse%
\ id{\isacharunderscore}{\kern0pt}oems\isactrlsub l\isactrlsub e\isactrlsub m\isactrlsub m\isactrlsub a{\isacharcolon}{\kern0pt}\isanewline}%
\SNIP{lemma:id-oemslemma-1}{%
\isamarkupcmt{Skeleton for proving the invariant (4) on arbitrary BrakeComponents%
}\isanewline}%
\SNIP{lemma:id-oemslemma-2}{%
\ \ \isakeywordTWO{fixes}\ a\ {\isacharcolon}{\kern0pt}{\isacharcolon}{\kern0pt}\ {\isachardoublequoteopen}BrakeComponent{\isachardoublequoteclose}\isanewline}%
\SNIP{lemma:id-oemslemma-3}{%
\ \ \isakeywordTWO{shows}\ {\isachardoublequoteopen}{\isasymtau}\ {\isasymTurnstile}\ Id{\isacharunderscore}{\kern0pt}OEMs\isactrlsub i\isactrlsub n\isactrlsub v\ a{\isachardoublequoteclose}\isanewline}%
\SNIP{lemma:id-oemslemma-4}{%
\isadelimproof
\endisadelimproof
\isatagproof
\isakeywordONE{proof}\isamarkupfalse%
\ {\isacharparenleft}{\kern0pt}unfold\ Id{\isacharunderscore}{\kern0pt}OEMs\isactrlsub i\isactrlsub n\isactrlsub v{\isacharunderscore}{\kern0pt}def{\isacharparenright}{\kern0pt}%
\endisatagproof
\isanewline}%
\SNIP{lemma:id-oemslemma-5}{%
\isatagproof
\ \ \isakeywordONE{from}\isamarkupfalse%
\ id{\isacharunderscore}{\kern0pt}ids\isactrlsub l\isactrlsub e\isactrlsub m\isactrlsub m\isactrlsub a\ foundation{\isadigit{1}}{\isadigit{0}}{\isacharprime}{\kern0pt}%
\endisatagproof
\isanewline}%
\SNIP{lemma:id-oemslemma-6}{%
\isatagproof
\ \ \isakeywordONE{have}\isamarkupfalse%
\ {\isachardoublequoteopen}{\isasymtau}\ {\isasymTurnstile}\ {\isacharparenleft}{\kern0pt}Namespace\ {\isachardot}{\kern0pt}allInstances{\isacharparenleft}{\kern0pt}{\isacharparenright}{\kern0pt}{\isacharminus}{\kern0pt}{\isachargreater}{\kern0pt}select\isactrlsub S\isactrlsub e\isactrlsub t{\isacharparenleft}{\kern0pt}m{\isacharbar}{\kern0pt}a\ {\isasymsim}\ m{\isacharparenright}{\kern0pt}{\isacharminus}{\kern0pt}{\isachargreater}{\kern0pt}size\isactrlsub S\isactrlsub e\isactrlsub t{\isacharparenleft}{\kern0pt}{\isacharparenright}{\kern0pt}\ {\isasymtriangleq}\ {\isasymone}{\isacharparenright}{\kern0pt}{\isachardoublequoteclose}%
\endisatagproof
\isanewline}%
\SNIP{lemma:id-oemslemma-7}{%
\isatagproof
\ \ \ \ \isakeywordONE{unfolding}\isamarkupfalse%
\ Id{\isacharunderscore}{\kern0pt}IDs\isactrlsub i\isactrlsub n\isactrlsub v{\isacharunderscore}{\kern0pt}def%
\endisatagproof
\isanewline}%
\SNIP{lemma:id-oemslemma-8}{%
\isatagproof
\ \ \ \ \isakeywordONE{by}\isamarkupfalse%
\ metis%
\endisatagproof
\isanewline}%
\SNIP{lemma:id-oemslemma-9}{%
\isatagproof
\ \ \isakeywordONE{then}\isamarkupfalse%
\ \isakeywordTHREE{obtain}\isamarkupfalse%
\ m\ {\isacharcolon}{\kern0pt}{\isacharcolon}{\kern0pt}\ {\isachardoublequoteopen}Namespace{\isachardoublequoteclose}\ \isakeywordTWO{where}%
\endisatagproof
\isanewline}%
\SNIP{lemma:id-oemslemma-10}{%
\isatagproof
\ \ \ \ {\isachardoublequoteopen}{\isasymtau}\ {\isasymTurnstile}\ {\isacharparenleft}{\kern0pt}Namespace\ {\isachardot}{\kern0pt}allInstances{\isacharparenleft}{\kern0pt}{\isacharparenright}{\kern0pt}{\isacharminus}{\kern0pt}{\isachargreater}{\kern0pt}select\isactrlsub S\isactrlsub e\isactrlsub t{\isacharparenleft}{\kern0pt}m\ {\isacharbar}{\kern0pt}\ a\ {\isasymsim}\ m{\isacharparenright}{\kern0pt}%
\endisatagproof
\isanewline}%
\SNIP{lemma:id-oemslemma-11}{%
\isatagproof
\ \ \ \ \ \ \ \ \ \ \ \ {\isacharminus}{\kern0pt}{\isachargreater}{\kern0pt}asSequence\isactrlsub S\isactrlsub e\isactrlsub t{\isacharparenleft}{\kern0pt}{\isacharparenright}{\kern0pt}{\isacharminus}{\kern0pt}{\isachargreater}{\kern0pt}first\isactrlsub S\isactrlsub e\isactrlsub q{\isacharparenleft}{\kern0pt}{\isacharparenright}{\kern0pt}\ {\isasymtriangleq}\ m{\isacharparenright}{\kern0pt}{\isachardoublequoteclose}%
\endisatagproof
\isanewline}%
\SNIP{lemma:id-oemslemma-12}{%
\isatagproof
\ \ \ \ \isakeywordONE{using}\isamarkupfalse%
\ StrongEq{\isacharunderscore}{\kern0pt}L{\isacharunderscore}{\kern0pt}sym\ StrongEq{\isacharunderscore}{\kern0pt}L{\isacharunderscore}{\kern0pt}trans\ StrongEq{\isacharunderscore}{\kern0pt}refl%
\endisatagproof
\isanewline}%
\SNIP{lemma:id-oemslemma-13}{%
\isatagproof
\ \ \ \ \isakeywordONE{by}\isamarkupfalse%
\ metis%
\endisatagproof
\isanewline}%
\SNIP{lemma:id-oemslemma-14}{%
\isatagproof
\ \ \isakeywordONE{then}\isamarkupfalse%
\ \isakeywordTHREE{obtain}\isamarkupfalse%
\ p\ {\isacharcolon}{\kern0pt}{\isacharcolon}{\kern0pt}\ {\isachardoublequoteopen}Parameter{\isachardoublequoteclose}\ \isakeywordTWO{where}%
\endisatagproof
\isanewline}%
\SNIP{lemma:id-oemslemma-15}{%
\isatagproof
\ \ \ \ \ {\isachardoublequoteopen}{\isasymtau}\ {\isasymTurnstile}\ {\isacharparenleft}{\kern0pt}m\ {\isachardot}{\kern0pt}parameters%
\endisatagproof
\isanewline}%
\SNIP{lemma:id-oemslemma-16}{%
\isatagproof
\ \ \ \ \ \ \ \ {\isacharminus}{\kern0pt}{\isachargreater}{\kern0pt}select\isactrlsub S\isactrlsub e\isactrlsub t{\isacharparenleft}{\kern0pt}c\ {\isacharbar}{\kern0pt}\ c\ {\isachardot}{\kern0pt}name\isactrlsub P\isactrlsub a\isactrlsub r\isactrlsub a\isactrlsub m\isactrlsub e\isactrlsub t\isactrlsub e\isactrlsub r\ {\isasymdoteq}\ {\isasymo}{\isasyme}{\isasymm}\ {\isasymn}{\isasymu}{\isasymm}{\isasymb}{\isasyme}{\isasymr}{\isacharparenright}{\kern0pt}\ {\isasymtriangleq}\ Set{\isacharbraceleft}{\kern0pt}p{\isacharbraceright}{\kern0pt}{\isacharparenright}{\kern0pt}{\isachardoublequoteclose}\endisatagproof
\isadelimproof
\endisadelimproof
\isadelimproof
\endisadelimproof
\isanewline}%
\SNIP{lemma:id-oemslemma-17}{%
\isadelimproof
\ \ \endisadelimproof
\isatagproof
\isakeywordONE{moreover}\isamarkupfalse%
\ \isakeywordONE{have}\isamarkupfalse%
\ {\isachardoublequoteopen}{\isasymtau}\ {\isasymTurnstile}\ {\isacharparenleft}{\kern0pt}p\ {\isachardot}{\kern0pt}oclAsType{\isacharparenleft}{\kern0pt}NumericParameter{\isacharparenright}{\kern0pt}{\isachardot}{\kern0pt}value\isactrlsub N\isactrlsub u\isactrlsub m\isactrlsub e\isactrlsub r\isactrlsub i\isactrlsub c\isactrlsub P\isactrlsub a\isactrlsub r\isactrlsub a\isactrlsub m\isactrlsub e\isactrlsub t\isactrlsub e\isactrlsub r%
\endisatagproof
\isanewline}%
\SNIP{lemma:id-oemslemma-18}{%
\isatagproof
\ \ \ \ \ \ \ \ \ \ \ \ \ \ \ \ \ \ \ \ \ \ \ \ {\isasymtriangleq}\ {\isacharparenleft}{\kern0pt}a\ {\isachardot}{\kern0pt}OEM{\isacharunderscore}{\kern0pt}number\isactrlsub B\isactrlsub r\isactrlsub a\isactrlsub k\isactrlsub e\isactrlsub C\isactrlsub o\isactrlsub m\isactrlsub p\isactrlsub o\isactrlsub n\isactrlsub e\isactrlsub n\isactrlsub t{\isacharminus}{\kern0pt}{\isachargreater}{\kern0pt}oclAsType\isactrlsub I\isactrlsub n\isactrlsub t{\isacharparenleft}{\kern0pt}Real{\isacharparenright}{\kern0pt}{\isacharparenright}{\kern0pt}{\isacharparenright}{\kern0pt}{\isachardoublequoteclose}\endisatagproof
\isadelimproof
\endisadelimproof
\isadelimproof
\endisadelimproof
\isanewline}%
\SNIP{lemma:id-oemslemma-19}{%
\isadelimproof
\ \ \endisadelimproof
\isatagproof
\isakeywordONE{ultimately}\isamarkupfalse%
\ \isakeywordTHREE{show}\isamarkupfalse%
\endisatagproof
\isanewline}%
\SNIP{lemma:id-oemslemma-20}{%
\isatagproof
\ \ \ \ {\isachardoublequoteopen}{\isasymtau}\ {\isasymTurnstile}\ {\isacharparenleft}{\kern0pt}Namespace\ {\isachardot}{\kern0pt}allInstances{\isacharparenleft}{\kern0pt}{\isacharparenright}{\kern0pt}{\isacharminus}{\kern0pt}{\isachargreater}{\kern0pt}select\isactrlsub S\isactrlsub e\isactrlsub t{\isacharparenleft}{\kern0pt}m{\isacharbar}{\kern0pt}a\ {\isasymsim}\ m{\isacharparenright}{\kern0pt}%
\endisatagproof
\isanewline}%
\SNIP{lemma:id-oemslemma-21}{%
\isatagproof
\ \ \ \ \ \ \ \ \ \ {\isacharminus}{\kern0pt}{\isachargreater}{\kern0pt}asSequence\isactrlsub S\isactrlsub e\isactrlsub t{\isacharparenleft}{\kern0pt}{\isacharparenright}{\kern0pt}{\isacharminus}{\kern0pt}{\isachargreater}{\kern0pt}first\isactrlsub S\isactrlsub e\isactrlsub q{\isacharparenleft}{\kern0pt}{\isacharparenright}{\kern0pt}{\isachardot}{\kern0pt}parameters%
\endisatagproof
\isanewline}%
\SNIP{lemma:id-oemslemma-22}{%
\isatagproof
\ \ \ \ \ \ \ \ \ \ \ \ {\isacharminus}{\kern0pt}{\isachargreater}{\kern0pt}select\isactrlsub S\isactrlsub e\isactrlsub t{\isacharparenleft}{\kern0pt}c{\isacharbar}{\kern0pt}c\ {\isachardot}{\kern0pt}name\isactrlsub P\isactrlsub a\isactrlsub r\isactrlsub a\isactrlsub m\isactrlsub e\isactrlsub t\isactrlsub e\isactrlsub r\ {\isasymdoteq}\ {\isasymo}{\isasyme}{\isasymm}\ {\isasymn}{\isasymu}{\isasymm}{\isasymb}{\isasyme}{\isasymr}{\isacharparenright}{\kern0pt}%
\endisatagproof
\isanewline}%
\SNIP{lemma:id-oemslemma-23}{%
\isatagproof
\ \ \ \ \ \ \ \ \ \ {\isacharminus}{\kern0pt}{\isachargreater}{\kern0pt}asSequence\isactrlsub S\isactrlsub e\isactrlsub t{\isacharparenleft}{\kern0pt}{\isacharparenright}{\kern0pt}{\isacharminus}{\kern0pt}{\isachargreater}{\kern0pt}first\isactrlsub S\isactrlsub e\isactrlsub q{\isacharparenleft}{\kern0pt}{\isacharparenright}{\kern0pt}{\isachardot}{\kern0pt}oclAsType{\isacharparenleft}{\kern0pt}NumericParameter{\isacharparenright}{\kern0pt}%
\endisatagproof
\isanewline}%
\SNIP{lemma:id-oemslemma-24}{%
\isatagproof
\ \ \ \ \ \ {\isachardot}{\kern0pt}value\isactrlsub N\isactrlsub u\isactrlsub m\isactrlsub e\isactrlsub r\isactrlsub i\isactrlsub c\isactrlsub P\isactrlsub a\isactrlsub r\isactrlsub a\isactrlsub m\isactrlsub e\isactrlsub t\isactrlsub e\isactrlsub r\ {\isasymtriangleq}\ {\isacharparenleft}{\kern0pt}{\isacharparenleft}{\kern0pt}a\ {\isachardot}{\kern0pt}OEM{\isacharunderscore}{\kern0pt}number\isactrlsub B\isactrlsub r\isactrlsub a\isactrlsub k\isactrlsub e\isactrlsub C\isactrlsub o\isactrlsub m\isactrlsub p\isactrlsub o\isactrlsub n\isactrlsub e\isactrlsub n\isactrlsub t{\isacharparenright}{\kern0pt}%
\endisatagproof
\isanewline}%
\SNIP{lemma:id-oemslemma-25}{%
\isatagproof
\ \ \ \ \ \ \ \ \ \ \ \ \ \ \ \ \ \ \ \ \ \ \ \ \ \ \ \ \ \ \ \ {\isacharminus}{\kern0pt}{\isachargreater}{\kern0pt}oclAsType\isactrlsub I\isactrlsub n\isactrlsub t{\isacharparenleft}{\kern0pt}Real{\isacharparenright}{\kern0pt}{\isacharparenright}{\kern0pt}{\isacharparenright}{\kern0pt}{\isachardoublequoteclose}\endisatagproof
\isadelimproof
\endisadelimproof
\isadelimproof
\endisadelimproof
\isatagproof
\isakeywordONE{qed}\isamarkupfalse%
\endisatagproof
\isadelimproof
\endisadelimproof
}%
\SNIP{lemma:id-specslemma-0}{%
\setisabellecontext{OCL{\isacharunderscore}{\kern0pt}Reactions}%
\isakeywordONE{lemma}\isamarkupfalse%
\ id{\isacharunderscore}{\kern0pt}specs\isactrlsub l\isactrlsub e\isactrlsub m\isactrlsub m\isactrlsub a{\isacharcolon}{\kern0pt}\isanewline}%
\SNIP{lemma:id-specslemma-1}{%
\isamarkupcmt{Skeleton for proving the invariant (5) on arbitrary BrakeComponents%
}\isanewline}%
\SNIP{lemma:id-specslemma-2}{%
\ \ \isakeywordTWO{fixes}\ a\ {\isacharcolon}{\kern0pt}{\isacharcolon}{\kern0pt}\ {\isachardoublequoteopen}BrakeComponent{\isachardoublequoteclose}\isanewline}%
\SNIP{lemma:id-specslemma-3}{%
\ \ \isakeywordTWO{shows}\ {\isachardoublequoteopen}{\isasymtau}\ {\isasymTurnstile}\ Id{\isacharunderscore}{\kern0pt}Specs\isactrlsub i\isactrlsub n\isactrlsub v\ a{\isachardoublequoteclose}\isanewline}%
\SNIP{lemma:id-specslemma-4}{%
\isadelimproof
\endisadelimproof
\isatagproof
\isakeywordONE{proof}\isamarkupfalse%
\ {\isacharparenleft}{\kern0pt}unfold\ Id{\isacharunderscore}{\kern0pt}Specs\isactrlsub i\isactrlsub n\isactrlsub v{\isacharunderscore}{\kern0pt}def{\isacharparenright}{\kern0pt}%
\endisatagproof
\isanewline}%
\SNIP{lemma:id-specslemma-5}{%
\isatagproof
\ \ \isakeywordONE{from}\isamarkupfalse%
\ id{\isacharunderscore}{\kern0pt}ids\isactrlsub l\isactrlsub e\isactrlsub m\isactrlsub m\isactrlsub a\ foundation{\isadigit{1}}{\isadigit{0}}{\isacharprime}{\kern0pt}%
\endisatagproof
\isanewline}%
\SNIP{lemma:id-specslemma-6}{%
\isatagproof
\ \ \isakeywordONE{have}\isamarkupfalse%
\ {\isachardoublequoteopen}{\isasymtau}\ {\isasymTurnstile}\ {\isacharparenleft}{\kern0pt}Namespace\ {\isachardot}{\kern0pt}allInstances{\isacharparenleft}{\kern0pt}{\isacharparenright}{\kern0pt}{\isacharminus}{\kern0pt}{\isachargreater}{\kern0pt}select\isactrlsub S\isactrlsub e\isactrlsub t{\isacharparenleft}{\kern0pt}m{\isacharbar}{\kern0pt}a\ {\isasymsim}\ m{\isacharparenright}{\kern0pt}{\isacharminus}{\kern0pt}{\isachargreater}{\kern0pt}size\isactrlsub S\isactrlsub e\isactrlsub t{\isacharparenleft}{\kern0pt}{\isacharparenright}{\kern0pt}\ {\isasymtriangleq}\ {\isasymone}{\isacharparenright}{\kern0pt}{\isachardoublequoteclose}%
\endisatagproof
\isanewline}%
\SNIP{lemma:id-specslemma-7}{%
\isatagproof
\ \ \ \ \isakeywordONE{unfolding}\isamarkupfalse%
\ Id{\isacharunderscore}{\kern0pt}IDs\isactrlsub i\isactrlsub n\isactrlsub v{\isacharunderscore}{\kern0pt}def%
\endisatagproof
\isanewline}%
\SNIP{lemma:id-specslemma-8}{%
\isatagproof
\ \ \ \ \isakeywordONE{by}\isamarkupfalse%
\ metis%
\endisatagproof
\isanewline}%
\SNIP{lemma:id-specslemma-9}{%
\isatagproof
\ \ \isakeywordONE{then}\isamarkupfalse%
\ \isakeywordTHREE{obtain}\isamarkupfalse%
\ m\ {\isacharcolon}{\kern0pt}{\isacharcolon}{\kern0pt}\ {\isachardoublequoteopen}Namespace{\isachardoublequoteclose}\ \isakeywordTWO{where}%
\endisatagproof
\isanewline}%
\SNIP{lemma:id-specslemma-10}{%
\isatagproof
\ \ \ \ {\isachardoublequoteopen}{\isasymtau}\ {\isasymTurnstile}\ {\isacharparenleft}{\kern0pt}Namespace\ {\isachardot}{\kern0pt}allInstances{\isacharparenleft}{\kern0pt}{\isacharparenright}{\kern0pt}{\isacharminus}{\kern0pt}{\isachargreater}{\kern0pt}select\isactrlsub S\isactrlsub e\isactrlsub t{\isacharparenleft}{\kern0pt}m\ {\isacharbar}{\kern0pt}\ a\ {\isasymsim}\ m{\isacharparenright}{\kern0pt}%
\endisatagproof
\isanewline}%
\SNIP{lemma:id-specslemma-11}{%
\isatagproof
\ \ \ \ \ \ \ \ \ \ \ \ {\isacharminus}{\kern0pt}{\isachargreater}{\kern0pt}asSequence\isactrlsub S\isactrlsub e\isactrlsub t{\isacharparenleft}{\kern0pt}{\isacharparenright}{\kern0pt}{\isacharminus}{\kern0pt}{\isachargreater}{\kern0pt}first\isactrlsub S\isactrlsub e\isactrlsub q{\isacharparenleft}{\kern0pt}{\isacharparenright}{\kern0pt}\ {\isasymtriangleq}\ m{\isacharparenright}{\kern0pt}{\isachardoublequoteclose}%
\endisatagproof
\isanewline}%
\SNIP{lemma:id-specslemma-12}{%
\isatagproof
\ \ \ \ \isakeywordONE{using}\isamarkupfalse%
\ StrongEq{\isacharunderscore}{\kern0pt}refl\ foundation{\isadigit{1}}%
\endisatagproof
\isanewline}%
\SNIP{lemma:id-specslemma-13}{%
\isatagproof
\ \ \ \ \isakeywordONE{by}\isamarkupfalse%
\ metis%
\endisatagproof
\isanewline}%
\SNIP{lemma:id-specslemma-14}{%
\isatagproof
\ \ \isakeywordONE{then}\isamarkupfalse%
\ \isakeywordTHREE{obtain}\isamarkupfalse%
\ p\ {\isacharcolon}{\kern0pt}{\isacharcolon}{\kern0pt}\ {\isachardoublequoteopen}Parameter{\isachardoublequoteclose}\ \isakeywordTWO{where}%
\endisatagproof
\isanewline}%
\SNIP{lemma:id-specslemma-15}{%
\isatagproof
\ \ \ \ \ {\isachardoublequoteopen}{\isasymtau}\ {\isasymTurnstile}\ {\isacharparenleft}{\kern0pt}m\ {\isachardot}{\kern0pt}parameters{\isacharminus}{\kern0pt}{\isachargreater}{\kern0pt}select\isactrlsub S\isactrlsub e\isactrlsub t{\isacharparenleft}{\kern0pt}c\ {\isacharbar}{\kern0pt}\ c\ {\isachardot}{\kern0pt}name\isactrlsub P\isactrlsub a\isactrlsub r\isactrlsub a\isactrlsub m\isactrlsub e\isactrlsub t\isactrlsub e\isactrlsub r\ {\isasymdoteq}\ {\isasyms}{\isasymp}{\isasyme}{\isasymc}{\isasymi}{\isasymf}{\isasymi}{\isasymc}{\isasyma}{\isasymt}{\isasymi}{\isasymo}{\isasymn}\ {\isasymt}{\isasymy}{\isasymp}{\isasyme}{\isacharparenright}{\kern0pt}%
\endisatagproof
\isanewline}%
\SNIP{lemma:id-specslemma-16}{%
\isatagproof
\ \ \ \ \ \ \ \ \ \ \ \ \ \ {\isasymtriangleq}\ Set{\isacharbraceleft}{\kern0pt}p{\isacharbraceright}{\kern0pt}{\isacharparenright}{\kern0pt}{\isachardoublequoteclose}\endisatagproof
\isadelimproof
\endisadelimproof
\isadelimproof
\endisadelimproof
\isanewline}%
\SNIP{lemma:id-specslemma-17}{%
\isadelimproof
\ \ \endisadelimproof
\isatagproof
\isakeywordONE{moreover}\isamarkupfalse%
\ \isakeywordONE{have}\isamarkupfalse%
\ {\isachardoublequoteopen}{\isasymtau}\ {\isasymTurnstile}\ {\isacharparenleft}{\kern0pt}p\ {\isachardot}{\kern0pt}oclAsType{\isacharparenleft}{\kern0pt}StringParameter{\isacharparenright}{\kern0pt}{\isachardot}{\kern0pt}value\isactrlsub S\isactrlsub t\isactrlsub r\isactrlsub i\isactrlsub n\isactrlsub g\isactrlsub P\isactrlsub a\isactrlsub r\isactrlsub a\isactrlsub m\isactrlsub e\isactrlsub t\isactrlsub e\isactrlsub r%
\endisatagproof
\isanewline}%
\SNIP{lemma:id-specslemma-18}{%
\isatagproof
\ \ \ \ \ \ \ \ \ \ \ \ \ \ \ \ \ \ \ \ \ \ \ \ {\isasymtriangleq}\ {\isacharparenleft}{\kern0pt}a\ {\isachardot}{\kern0pt}specificationType\isactrlsub B\isactrlsub r\isactrlsub a\isactrlsub k\isactrlsub e\isactrlsub C\isactrlsub o\isactrlsub m\isactrlsub p\isactrlsub o\isactrlsub n\isactrlsub e\isactrlsub n\isactrlsub t{\isacharparenright}{\kern0pt}{\isacharparenright}{\kern0pt}{\isachardoublequoteclose}\endisatagproof
\isadelimproof
\endisadelimproof
\isadelimproof
\endisadelimproof
\isanewline}%
\SNIP{lemma:id-specslemma-19}{%
\isadelimproof
\ \ \endisadelimproof
\isatagproof
\isakeywordONE{ultimately}\isamarkupfalse%
\ \isakeywordTHREE{show}\isamarkupfalse%
\endisatagproof
\isanewline}%
\SNIP{lemma:id-specslemma-20}{%
\isatagproof
\ \ \ \ {\isachardoublequoteopen}{\isasymtau}\ {\isasymTurnstile}\ {\isacharparenleft}{\kern0pt}Namespace\ {\isachardot}{\kern0pt}allInstances{\isacharparenleft}{\kern0pt}{\isacharparenright}{\kern0pt}{\isacharminus}{\kern0pt}{\isachargreater}{\kern0pt}select\isactrlsub S\isactrlsub e\isactrlsub t{\isacharparenleft}{\kern0pt}m{\isacharbar}{\kern0pt}a\ {\isasymsim}\ m{\isacharparenright}{\kern0pt}%
\endisatagproof
\isanewline}%
\SNIP{lemma:id-specslemma-21}{%
\isatagproof
\ \ \ \ \ \ {\isacharminus}{\kern0pt}{\isachargreater}{\kern0pt}asSequence\isactrlsub S\isactrlsub e\isactrlsub t{\isacharparenleft}{\kern0pt}{\isacharparenright}{\kern0pt}{\isacharminus}{\kern0pt}{\isachargreater}{\kern0pt}first\isactrlsub S\isactrlsub e\isactrlsub q{\isacharparenleft}{\kern0pt}{\isacharparenright}{\kern0pt}{\isachardot}{\kern0pt}parameters%
\endisatagproof
\isanewline}%
\SNIP{lemma:id-specslemma-22}{%
\isatagproof
\ \ \ \ \ \ \ \ {\isacharminus}{\kern0pt}{\isachargreater}{\kern0pt}select\isactrlsub S\isactrlsub e\isactrlsub t{\isacharparenleft}{\kern0pt}c\ {\isacharbar}{\kern0pt}\ c\ {\isachardot}{\kern0pt}name\isactrlsub P\isactrlsub a\isactrlsub r\isactrlsub a\isactrlsub m\isactrlsub e\isactrlsub t\isactrlsub e\isactrlsub r\ {\isasymdoteq}\ {\isasyms}{\isasymp}{\isasyme}{\isasymc}{\isasymi}{\isasymf}{\isasymi}{\isasymc}{\isasyma}{\isasymt}{\isasymi}{\isasymo}{\isasymn}\ {\isasymt}{\isasymy}{\isasymp}{\isasyme}{\isacharparenright}{\kern0pt}%
\endisatagproof
\isanewline}%
\SNIP{lemma:id-specslemma-23}{%
\isatagproof
\ \ \ \ \ \ \ \ {\isacharminus}{\kern0pt}{\isachargreater}{\kern0pt}asSequence\isactrlsub S\isactrlsub e\isactrlsub t{\isacharparenleft}{\kern0pt}{\isacharparenright}{\kern0pt}{\isacharminus}{\kern0pt}{\isachargreater}{\kern0pt}first\isactrlsub S\isactrlsub e\isactrlsub q{\isacharparenleft}{\kern0pt}{\isacharparenright}{\kern0pt}{\isachardot}{\kern0pt}oclAsType{\isacharparenleft}{\kern0pt}StringParameter{\isacharparenright}{\kern0pt}%
\endisatagproof
\isanewline}%
\SNIP{lemma:id-specslemma-24}{%
\isatagproof
\ \ \ \ \ \ \ \ \ \ {\isachardot}{\kern0pt}value\isactrlsub S\isactrlsub t\isactrlsub r\isactrlsub i\isactrlsub n\isactrlsub g\isactrlsub P\isactrlsub a\isactrlsub r\isactrlsub a\isactrlsub m\isactrlsub e\isactrlsub t\isactrlsub e\isactrlsub r\ {\isasymtriangleq}\ {\isacharparenleft}{\kern0pt}a\ {\isachardot}{\kern0pt}specificationType\isactrlsub B\isactrlsub r\isactrlsub a\isactrlsub k\isactrlsub e\isactrlsub C\isactrlsub o\isactrlsub m\isactrlsub p\isactrlsub o\isactrlsub n\isactrlsub e\isactrlsub n\isactrlsub t{\isacharparenright}{\kern0pt}{\isacharparenright}{\kern0pt}{\isachardoublequoteclose}\endisatagproof
\isadelimproof
\endisadelimproof
\isadelimproof
\endisadelimproof
\isatagproof
\isakeywordONE{qed}\isamarkupfalse%
\endisatagproof
\isadelimproof
\endisadelimproof
}%
\SNIP{lemma:id-fittinglemma-0}{%
\setisabellecontext{OCL{\isacharunderscore}{\kern0pt}Reactions}%
\isakeywordONE{lemma}\isamarkupfalse%
\ id{\isacharunderscore}{\kern0pt}fitting\isactrlsub l\isactrlsub e\isactrlsub m\isactrlsub m\isactrlsub a{\isacharcolon}{\kern0pt}\isanewline}%
\SNIP{lemma:id-fittinglemma-1}{%
\isamarkupcmt{Skeleton for proving the invariant (6) on arbitrary BrakeComponents%
}\isanewline}%
\SNIP{lemma:id-fittinglemma-2}{%
\ \ \isakeywordTWO{fixes}\ a\ {\isacharcolon}{\kern0pt}{\isacharcolon}{\kern0pt}\ {\isachardoublequoteopen}BrakeComponent{\isachardoublequoteclose}\isanewline}%
\SNIP{lemma:id-fittinglemma-3}{%
\ \ \isakeywordTWO{shows}\ {\isachardoublequoteopen}{\isasymtau}\ {\isasymTurnstile}\ Id{\isacharunderscore}{\kern0pt}Fitting\isactrlsub i\isactrlsub n\isactrlsub v\ a{\isachardoublequoteclose}\isanewline}%
\SNIP{lemma:id-fittinglemma-4}{%
\isadelimproof
\endisadelimproof
\isatagproof
\isakeywordONE{proof}\isamarkupfalse%
\ {\isacharparenleft}{\kern0pt}unfold\ Id{\isacharunderscore}{\kern0pt}Fitting\isactrlsub i\isactrlsub n\isactrlsub v{\isacharunderscore}{\kern0pt}def{\isacharparenright}{\kern0pt}%
\endisatagproof
\isanewline}%
\SNIP{lemma:id-fittinglemma-5}{%
\isatagproof
\ \ \isakeywordONE{from}\isamarkupfalse%
\ id{\isacharunderscore}{\kern0pt}ids\isactrlsub l\isactrlsub e\isactrlsub m\isactrlsub m\isactrlsub a\ foundation{\isadigit{1}}{\isadigit{0}}{\isacharprime}{\kern0pt}%
\endisatagproof
\isanewline}%
\SNIP{lemma:id-fittinglemma-6}{%
\isatagproof
\ \ \isakeywordONE{have}\isamarkupfalse%
\ {\isachardoublequoteopen}{\isasymtau}\ {\isasymTurnstile}\ {\isacharparenleft}{\kern0pt}Namespace\ {\isachardot}{\kern0pt}allInstances{\isacharparenleft}{\kern0pt}{\isacharparenright}{\kern0pt}{\isacharminus}{\kern0pt}{\isachargreater}{\kern0pt}select\isactrlsub S\isactrlsub e\isactrlsub t{\isacharparenleft}{\kern0pt}m{\isacharbar}{\kern0pt}a\ {\isasymsim}\ m{\isacharparenright}{\kern0pt}{\isacharminus}{\kern0pt}{\isachargreater}{\kern0pt}size\isactrlsub S\isactrlsub e\isactrlsub t{\isacharparenleft}{\kern0pt}{\isacharparenright}{\kern0pt}\ {\isasymtriangleq}\ {\isasymone}{\isacharparenright}{\kern0pt}{\isachardoublequoteclose}%
\endisatagproof
\isanewline}%
\SNIP{lemma:id-fittinglemma-7}{%
\isatagproof
\ \ \ \ \isakeywordONE{unfolding}\isamarkupfalse%
\ Id{\isacharunderscore}{\kern0pt}IDs\isactrlsub i\isactrlsub n\isactrlsub v{\isacharunderscore}{\kern0pt}def%
\endisatagproof
\isanewline}%
\SNIP{lemma:id-fittinglemma-8}{%
\isatagproof
\ \ \ \ \isakeywordONE{by}\isamarkupfalse%
\ metis%
\endisatagproof
\isanewline}%
\SNIP{lemma:id-fittinglemma-9}{%
\isatagproof
\ \ \isakeywordONE{then}\isamarkupfalse%
\ \isakeywordTHREE{obtain}\isamarkupfalse%
\ m\ {\isacharcolon}{\kern0pt}{\isacharcolon}{\kern0pt}\ {\isachardoublequoteopen}Namespace{\isachardoublequoteclose}%
\endisatagproof
\isanewline}%
\SNIP{lemma:id-fittinglemma-10}{%
\isatagproof
\ \ \ \ \isakeywordTWO{where}\ {\isachardoublequoteopen}{\isasymtau}\ {\isasymTurnstile}\ {\isacharparenleft}{\kern0pt}Namespace\ {\isachardot}{\kern0pt}allInstances{\isacharparenleft}{\kern0pt}{\isacharparenright}{\kern0pt}{\isacharminus}{\kern0pt}{\isachargreater}{\kern0pt}select\isactrlsub S\isactrlsub e\isactrlsub t{\isacharparenleft}{\kern0pt}m\ {\isacharbar}{\kern0pt}\ a\ {\isasymsim}\ m{\isacharparenright}{\kern0pt}%
\endisatagproof
\isanewline}%
\SNIP{lemma:id-fittinglemma-11}{%
\isatagproof
\ \ \ \ \ \ \ \ \ \ \ \ \ \ \ \ \ \ {\isacharminus}{\kern0pt}{\isachargreater}{\kern0pt}asSequence\isactrlsub S\isactrlsub e\isactrlsub t{\isacharparenleft}{\kern0pt}{\isacharparenright}{\kern0pt}{\isacharminus}{\kern0pt}{\isachargreater}{\kern0pt}first\isactrlsub S\isactrlsub e\isactrlsub q{\isacharparenleft}{\kern0pt}{\isacharparenright}{\kern0pt}\ {\isasymtriangleq}\ m{\isacharparenright}{\kern0pt}{\isachardoublequoteclose}\endisatagproof
\isadelimproof
\endisadelimproof
\isadelimproof
\endisadelimproof
\isanewline}%
\SNIP{lemma:id-fittinglemma-12}{%
\isadelimproof
\ \ \endisadelimproof
\isatagproof
\isakeywordONE{then}\isamarkupfalse%
\ \isakeywordTHREE{obtain}\isamarkupfalse%
\ p\ {\isacharcolon}{\kern0pt}{\isacharcolon}{\kern0pt}\ {\isachardoublequoteopen}Parameter{\isachardoublequoteclose}\ \isakeywordTWO{where}%
\endisatagproof
\isanewline}%
\SNIP{lemma:id-fittinglemma-13}{%
\isatagproof
\ \ \ \ \ {\isachardoublequoteopen}{\isasymtau}\ {\isasymTurnstile}\ {\isacharparenleft}{\kern0pt}m\ {\isachardot}{\kern0pt}parameters{\isacharminus}{\kern0pt}{\isachargreater}{\kern0pt}select\isactrlsub S\isactrlsub e\isactrlsub t{\isacharparenleft}{\kern0pt}c\ {\isacharbar}{\kern0pt}\ c\ {\isachardot}{\kern0pt}name\isactrlsub P\isactrlsub a\isactrlsub r\isactrlsub a\isactrlsub m\isactrlsub e\isactrlsub t\isactrlsub e\isactrlsub r\ {\isasymdoteq}\ {\isasymf}{\isasymi}{\isasymt}{\isasymt}{\isasymi}{\isasymn}{\isasymg}\ {\isasymp}{\isasymo}{\isasyms}{\isasymi}{\isasymt}{\isasymi}{\isasymo}{\isasymn}{\isacharparenright}{\kern0pt}%
\endisatagproof
\isanewline}%
\SNIP{lemma:id-fittinglemma-14}{%
\isatagproof
\ \ \ \ \ \ \ \ \ \ \ \ {\isasymtriangleq}\ Set{\isacharbraceleft}{\kern0pt}p{\isacharbraceright}{\kern0pt}{\isacharparenright}{\kern0pt}{\isachardoublequoteclose}\endisatagproof
\isadelimproof
\endisadelimproof
\isadelimproof
\endisadelimproof
\isanewline}%
\SNIP{lemma:id-fittinglemma-15}{%
\isadelimproof
\ \ \endisadelimproof
\isatagproof
\isakeywordONE{moreover}\isamarkupfalse%
\ \isakeywordONE{have}\isamarkupfalse%
\ {\isachardoublequoteopen}{\isasymtau}\ {\isasymTurnstile}\ {\isacharparenleft}{\kern0pt}p\ {\isachardot}{\kern0pt}oclAsType{\isacharparenleft}{\kern0pt}StringParameter{\isacharparenright}{\kern0pt}{\isachardot}{\kern0pt}value\isactrlsub S\isactrlsub t\isactrlsub r\isactrlsub i\isactrlsub n\isactrlsub g\isactrlsub P\isactrlsub a\isactrlsub r\isactrlsub a\isactrlsub m\isactrlsub e\isactrlsub t\isactrlsub e\isactrlsub r%
\endisatagproof
\isanewline}%
\SNIP{lemma:id-fittinglemma-16}{%
\isatagproof
\ \ \ \ \ \ \ \ \ \ \ \ \ \ \ \ \ \ \ \ \ \ \ \ {\isasymtriangleq}\ {\isacharparenleft}{\kern0pt}a\ {\isachardot}{\kern0pt}fittingPosition\isactrlsub B\isactrlsub r\isactrlsub a\isactrlsub k\isactrlsub e\isactrlsub C\isactrlsub o\isactrlsub m\isactrlsub p\isactrlsub o\isactrlsub n\isactrlsub e\isactrlsub n\isactrlsub t{\isacharparenright}{\kern0pt}{\isacharparenright}{\kern0pt}{\isachardoublequoteclose}\endisatagproof
\isadelimproof
\endisadelimproof
\isadelimproof
\endisadelimproof
\isanewline}%
\SNIP{lemma:id-fittinglemma-17}{%
\isadelimproof
\ \ \endisadelimproof
\isatagproof
\isakeywordONE{ultimately}\isamarkupfalse%
\ \isakeywordTHREE{show}\isamarkupfalse%
\endisatagproof
\isanewline}%
\SNIP{lemma:id-fittinglemma-18}{%
\isatagproof
\ \ \ \ {\isachardoublequoteopen}{\isasymtau}\ {\isasymTurnstile}\ {\isacharparenleft}{\kern0pt}Namespace\ {\isachardot}{\kern0pt}allInstances{\isacharparenleft}{\kern0pt}{\isacharparenright}{\kern0pt}{\isacharminus}{\kern0pt}{\isachargreater}{\kern0pt}select\isactrlsub S\isactrlsub e\isactrlsub t{\isacharparenleft}{\kern0pt}m{\isacharbar}{\kern0pt}a\ {\isasymsim}\ m{\isacharparenright}{\kern0pt}%
\endisatagproof
\isanewline}%
\SNIP{lemma:id-fittinglemma-19}{%
\isatagproof
\ \ \ \ \ \ \ \ {\isacharminus}{\kern0pt}{\isachargreater}{\kern0pt}asSequence\isactrlsub S\isactrlsub e\isactrlsub t{\isacharparenleft}{\kern0pt}{\isacharparenright}{\kern0pt}{\isacharminus}{\kern0pt}{\isachargreater}{\kern0pt}first\isactrlsub S\isactrlsub e\isactrlsub q{\isacharparenleft}{\kern0pt}{\isacharparenright}{\kern0pt}{\isachardot}{\kern0pt}parameters%
\endisatagproof
\isanewline}%
\SNIP{lemma:id-fittinglemma-20}{%
\isatagproof
\ \ \ \ \ \ \ \ {\isacharminus}{\kern0pt}{\isachargreater}{\kern0pt}select\isactrlsub S\isactrlsub e\isactrlsub t{\isacharparenleft}{\kern0pt}c\ {\isacharbar}{\kern0pt}\ c\ {\isachardot}{\kern0pt}name\isactrlsub P\isactrlsub a\isactrlsub r\isactrlsub a\isactrlsub m\isactrlsub e\isactrlsub t\isactrlsub e\isactrlsub r\ {\isasymdoteq}\ {\isasymf}{\isasymi}{\isasymt}{\isasymt}{\isasymi}{\isasymn}{\isasymg}\ {\isasymp}{\isasymo}{\isasyms}{\isasymi}{\isasymt}{\isasymi}{\isasymo}{\isasymn}{\isacharparenright}{\kern0pt}%
\endisatagproof
\isanewline}%
\SNIP{lemma:id-fittinglemma-21}{%
\isatagproof
\ \ \ \ \ \ \ \ {\isacharminus}{\kern0pt}{\isachargreater}{\kern0pt}asSequence\isactrlsub S\isactrlsub e\isactrlsub t{\isacharparenleft}{\kern0pt}{\isacharparenright}{\kern0pt}{\isacharminus}{\kern0pt}{\isachargreater}{\kern0pt}first\isactrlsub S\isactrlsub e\isactrlsub q{\isacharparenleft}{\kern0pt}{\isacharparenright}{\kern0pt}{\isachardot}{\kern0pt}oclAsType{\isacharparenleft}{\kern0pt}StringParameter{\isacharparenright}{\kern0pt}%
\endisatagproof
\isanewline}%
\SNIP{lemma:id-fittinglemma-22}{%
\isatagproof
\ \ \ \ \ \ \ \ \ \ {\isachardot}{\kern0pt}value\isactrlsub S\isactrlsub t\isactrlsub r\isactrlsub i\isactrlsub n\isactrlsub g\isactrlsub P\isactrlsub a\isactrlsub r\isactrlsub a\isactrlsub m\isactrlsub e\isactrlsub t\isactrlsub e\isactrlsub r\ {\isasymtriangleq}\ {\isacharparenleft}{\kern0pt}a\ {\isachardot}{\kern0pt}fittingPosition\isactrlsub B\isactrlsub r\isactrlsub a\isactrlsub k\isactrlsub e\isactrlsub C\isactrlsub o\isactrlsub m\isactrlsub p\isactrlsub o\isactrlsub n\isactrlsub e\isactrlsub n\isactrlsub t{\isacharparenright}{\kern0pt}{\isacharparenright}{\kern0pt}{\isachardoublequoteclose}\endisatagproof
\isadelimproof
\endisadelimproof
\isadelimproof
\endisadelimproof
\isatagproof
\isakeywordONE{qed}\isamarkupfalse%
\endisatagproof
\isadelimproof
\endisadelimproof
}%
\SNIP{export_snippets:17a5b4-0}{%
\setisabellecontext{OCL{\isacharunderscore}{\kern0pt}Reactions}%
\isakeywordONE{export{\isacharunderscore}{\kern0pt}snippets}\isamarkupfalse%
}%
\SNIP{end:d2b567-0}{%
\setisabellecontext{OCL{\isacharunderscore}{\kern0pt}Reactions}%
\isadelimtheory
\endisadelimtheory
\isatagtheory
\isakeywordTWO{end}\isamarkupfalse%
\endisatagtheory
\isadelimtheory
\endisadelimtheory
}%
 
\def\isadelimtheory{}\def\endisadelimtheory{}
\def\isatagtheory{}\def\endisatagtheory{}

\def\isadelimdocument{}\def\endisadelimdocument{}

\def\isatagdocument{}\def\endisatagdocument{}

\def\isadelimproof{}\def\endisadelimproof{}
\def\isatagproof{}\def\endisatagproof{}

\newcommand{\GetSnip}[1]{%
    \ifcsname snippet--#1\endcsname%
        \csname snippet--#1\endcsname%
    \else%
        \PackageWarning{snips}{Snippet ``#1'' is undefined.}%
        \emph{Warning: Snippet ``#1'' is undefined.}%
    \fi%
}

\newcommand{\Snippet}[1]{{%
  \newcount\i
  \i=0
  \loop
    \GetSnip{#1-\the\i}%
    \advance \i 1
  \ifcsname snippet--#1-\the\i\endcsname
  \repeat
}}

\newcommand{\SnippetPart}[3]{{%
  \newcount\i
  \i=#1
  \loop
    \ifnum \i=#2
      \renewcommand{\isanewline}{}%
    \fi
    \GetSnip{#3-\the\i}%
    \advance \i 1
    \ifnum \i>#2 {}
    \else \repeat
}}

\lstdefinelanguage{myOCL}{%
  language=OCL,
  morekeywords={let, in, forAll, ->, exists, select, size, <>}            %
}

\usepackage{float}

\newcommand{\newcontent}[1]{#1}
\newenvironment{newcontentenv}%
  {\normalcolor}{\normalcolor}

\usepackage[%
    disable,
    colorinlistoftodos,
    backgroundcolor=white,
    textsize=footnotesize
    ]{todonotes}

\makeatletter
\def\ifemptyarg#1{%
  \if\relax\detokenize{#1}\relax %
    \expandafter\@firstoftwo
  \else
    \expandafter\@secondoftwo
  \fi}
\makeatother

\newcounter{todoListItemS}

\def\commStr{Comm}
\def\todoStr{Todo}

\newcommand{\defineCommMacro}[2]{%
  \expandafter\newcommand\csname #1\commStr\endcsname[2][]{%
\ifemptyarg{##1}{%
  \vspace{0.5em}
  \stepcounter{todoListItemS}
        \todo[inline,bordercolor=#2]{%
        \textbf{{\color{#2}Comment~[\uppercase{#1}~\thetodoListItemS]:}}~##2%
        }
  \vspace{0.5em
  }}{%
  \vspace{0.5em}
    \stepcounter{todoListItemS}
        \todo[%
        		inline,
		bordercolor=#2, 
		caption={\textbf{{\color{#2}Comment~[\uppercase{#1}~\thetodoListItemS]:~##1}}}
	]{%
        \textbf{{\color{#2}Comment~[\uppercase{#1}~\thetodoListItemS]:}}~##2%
        }
  \vspace{0.5em}
        }
        }}
    
\newcommand{\defineTodoMacro}[2]{%
  \expandafter\newcommand\csname #1\todoStr\endcsname[2][]{%
\ifemptyarg{##1}{%
\stepcounter{todoListItemS}
  \vspace{0.5em}
        \todo[inline,bordercolor=#2]{%
        \textbf{{\color{#2}Todo~[\uppercase{#1}~\thetodoListItemS]:}}~##2%
        }
  \vspace{0.5em
  }}{%
  \stepcounter{todoListItemS}
  \vspace{0.5em}
        \todo[inline,bordercolor=#2, caption={\textbf{{\color{#2}Todo~[\uppercase{#1}~\thetodoListItemS]:~##1}}}]{%
        \textbf{{\color{#2}Todo~[\uppercase{#1}~\thetodoListItemS]:}}~##2%
        }
  \vspace{0.5em}
        }
        } 
}

\usepackage[
    final,
    commandnameprefix=always,
    deletedmarkup=sout,
    ]{changes}

\newcommand{\changesAuthorSetup}[3]{%
\definechangesauthor[name={#1}, color=#3]{#2}
\expandafter\newcommand\csname#2A\endcsname[1]{%
    \added[id=#2]{##1}
}
\expandafter\newcommand\csname#2D\endcsname[1]{%
    \added[id=#2]{##1}
}
\expandafter\newcommand\csname#2R\endcsname[2]{%
    \added[id=#2]{##1}{##2}
}
}

\colorlet{ALcolor}{red!70!black}  %
\defineCommMacro{al}{ALcolor}
\defineTodoMacro{al}{ALcolor}
\changesAuthorSetup{A. Lange}{al}{ALcolor}

\colorlet{MKcolor}{green!70!black}  %
\defineCommMacro{mk}{MKcolor}
\defineTodoMacro{mk}{MKcolor}
\changesAuthorSetup{M. Kirsten}{mk}{MKcolor}

\definecolor{RPcolor}{RGB}{99,0,60}  %
\defineCommMacro{rp}{RPcolor}
\defineTodoMacro{rp}{RPcolor}
\changesAuthorSetup{R. Pascual}{rp}{RPcolor}

\colorlet{TWcolor}{blue!70!black}  %
\defineCommMacro{tw}{TWcolor}
\defineTodoMacro{tw}{TWcolor}
\changesAuthorSetup{T. Weber}{tw}{TWcolor}

\colorlet{MScolor}{gray!70!black}  %
\defineCommMacro{ms}{MScolor}
\defineTodoMacro{ms}{MScolor}
\changesAuthorSetup{M. Sadeghi}{ms}{MScolor}

\colorlet{SGcolor}{orange!70!black}  %
\defineCommMacro{sg}{SGcolor}
\defineTodoMacro{sg}{SGcolor}
\changesAuthorSetup{S. Gupta}{sg}{SGcolor}

\colorlet{DScolor}{cyan!70!black}  %
\defineCommMacro{ds}{DScolor}
\defineTodoMacro{ds}{DScolor}
\changesAuthorSetup{D. Shea}{ds}{DScolor}

\definecolor{LKcolor}{RGB}{50,205,50}  %
\defineCommMacro{lk}{LKcolor}
\defineTodoMacro{lk}{LKcolor}
\changesAuthorSetup{L. König}{lk}{LKcolor}

\colorlet{TScolor}{violet!70!black}  %
\defineCommMacro{ts}{TScolor}
\defineTodoMacro{ts}{TScolor}
\changesAuthorSetup{T. Stübinger}{ts}{TScolor}

\usepackage[noabbrev,nameinlink]{cleveref}
\Crefname{section}{Sect.}{Sects.}
\crefname{section}{Sect.}{Sects.}
\Crefname{definition}{Def.}{Defs.}
\crefname{definition}{Def.}{Defs.}
\Crefname{proposition}{Prop.}{Props.}
\crefname{proposition}{Prop.}{Props.}
\Crefname{example}{Example}{Examples}
\crefname{example}{Example}{Examples}
\Crefname{figure}{Figure}{Figures}
\crefname{figure}{Figure}{Figures}
\Crefname{listing}{Listing}{Listings}
\crefname{listing}{Listing}{Listings}

\usepackage{xspace}
\newcommand{\vitruv}{%
\textsc{%
V\kern-1pt%
i\kern-.5pt%
t\kern-.5pt%
r\kern-.5pt%
u\kern-.5pt%
v\kern-.5pt%
i\kern-.5pt%
u\kern-.5pt%
s\kern-.5pt%
}\xspace}

\newcommand{\KeY}{\texorpdfstring{Ke\kern-.1emY\xspace}{KeY}}
\newcommand{\compone}{Car manufacturer\xspace}
\newcommand{\comptwo}{Supplier\xspace}

\newcommand{\mapping}[2]{\(#1\)-to-\(#2\)}

\begin{document}

\title{A Formal Embedding for Assessing the Complexity of Model Consistency}

\author*[1]{\fnm{Romain} \sur{Pascual}}\email{romain.pascual@centralesupelec.fr}
\author[2]{\fnm{Arne} \sur{Lange}}\email{arne.lange@kit.edu}
\author[3,2]{\fnm{Michael} \sur{Kirsten}}\email{michael.kirsten@ifi.lmu.de}
\author[2]{\fnm{Terru} \sur{Stübinger}}\email{stuebinger@kit.edu}
\author[2]{\fnm{Lars} \sur{König}}\email{lars.koenig@kit.edu}
\author[2]{\fnm{Thomas} \sur{Weber}}\email{thomas.weber@kit.edu}

\affil[1]{\orgdiv{MICS}, \orgname{CentraleSupélec, Université Paris-Saclay}, \orgaddress{\street{9~rue Joliot Curie}, \city{Gif-sur-Yvette}, \postcode{91190}, \country{France}}}

\affil[2]{\orgdiv{KASTEL Security Research Labs}, \orgname{Karlsruhe Institute of Technology~(KIT)}, \orgaddress{\street{Am Fasanengarten~5}, \city{Karlsruhe}, \postcode{76131}, \country{Germany}}}

\affil[3]{\orgdiv{Institute for Informatics}, \orgname{Ludwig-Maximilians-Universit{\"{a}}t M{\"{u}}nchen}, \orgaddress{\street{Oettingenstraße~67}, \city{Munich}, \postcode{80538}, \country{Germany}}}

\abstract{
Modeling and model-driven processes offer abstraction to cope with the increasing complexity of systems. Since federated models describe overlapping aspects of the same system, some information is shared, introducing redundancy. Maintaining consistency of such information is crucial to ensure a coherent system representation. In safety-critical domains, such consistency requirements often require formal verification to ensure strong correctness guarantees. However, the verification effort is influenced not only by the models themselves, but also by the structure and expressiveness of the consistency specifications. 
In this article, we examine the complexity of consistency from a formal perspective. We embed OCL-based consistency constraints into higher-order logic using the generic theorem prover Isabelle/HOL and analyze the resulting proof obligations. By identifying key dimensions that influence the verification effort, we aim to understand how the design of consistency specifications affects the formal reasoning required to assess them. We illustrate the approach via a case study of a car braking system, for which we construct a mechanized formalization of realistic metamodels and consistency constraints, and discuss metrics for their proof complexity. Understanding which structural aspects of consistency influence the verification effort provides a foundation for ultimately reducing unnecessary complexity while ensuring the required consistency constraint.
}


\maketitle

\section{Introduction}
\label{sec:intro}

Modern software and systems engineering mitigates complexity by structuring development around pragmatic abstractions as models~\citep{stachowiak_Allgemeine_1973}. Models capture relevant information about the domain in which the system operates and are progressively refined in the engineering process as additional details become available.
Since system development is an inherently collaborative effort, multiple stakeholders, developer teams, or organizations construct related and often overlapping models that
describe different views of a system.
Ensuring that these models remain \emph{consistent} is therefore essential to maintain the integrity and reliability of an engineering process~\citep{david2023model}.
Each model captures a specific concern to ensure a separation of responsibilities during development. Hence, only the entire collection of models provides a complete description of the intended system.
Models typically specify properties that overlap in their meaning or interact in their behavior. Therefore, model \emph{consistency} becomes a prerequisite for their \emph{joint realizability}~\citep{bowman_formal_2002}. Generally, any two models are consistent if they do not contradict each other, and otherwise, their conjunction cannot be simultaneously realized.

Inconsistencies hinder realization and may lead to systems that cannot be implemented. In contrast, a consistent collection of models reduces ambiguity and prevents contradictions while establishing confidence that the design results in a correct and semantically feasible system. Consistency checking is therefore both an integration prerequisite and a lightweight verification~\citep{david2023model}, similar to early formal validation~\citep{cederbladh_early_2024}.
Yet, the management of consistency for practical systems is challenging. Existing approaches range from lightweight checks to full-fledged formal verification, and offer only little insight into the cost of checking consistency. This cost depends on the \emph{complexity of consistency}: What makes some consistency relations more difficult to verify than others? Which features of the models or constraints drive that complexity? Such questions create the need to understand what this complexity is and what information it carries.

In this article, we introduce an exploratory and generic method for characterizing the complexity of consistency. We define a generic formal notion of correspondence and coextension, and we observe that many consistency constraints between modeling artifacts can be abstractly captured by fragments of the Object Constraint Language (OCL)~\citep{ObjectConstraintLanguage2014}. We employ the formal framework Featherweight~OCL~\citep{Featherweight_OCL-AFP}, a shallow embedding of OCL into higher-order logic. Therein, we transcribe the consistency constraints into the generic theorem prover Isabelle/HOL~\citep{nipkow2002isabelle}. This encoding makes the verification process explicit and allows us to integrate and \emph{measure} the effort of consistency checking by analyzing the generated proof obligations and the structure of their proofs.
\begin{newcontentenv}
In our measurement, we do not assess the cost of automatically \emph{evaluating} a consistency constraint on a fixed model instance, which Featherweight~OCL's own operational semantics could support directly; instead, we assess the complexity of constructing and structuring an interactive Isabelle/HOL \emph{proof} that a consistency specification holds for a given instance, and use this proof-engineering effort, together with structural properties of the specification itself, as a proxy for the complexity of the consistency specification, instrumenting our generic formal notion of coextension.
\end{newcontentenv}
Our abstract perspective contributes to the broader goals of verification and validation of a system by offering a formal lens on the effort required to ensure model consistency. To illustrate this idea, we use a collaborative automotive design example and highlight several key dimensions of complexity inspired by structural software metrics~\citep{chidamber_metrics_1994}. While not exhaustive, the selected dimensions are intrinsic to multi-model development and can guide future efforts toward better tool support and methodology.

We seek to explore both,
\begin{enumerate}%
  \item how the complexity of consistency constraints can be assessed, and
  \item which structural properties of models and constraints affect complexity the most.
\end{enumerate}

Our contributions are as follows:
\begin{itemize}
  \item We develop simple generic notions to express consistency in our formal embedding independently of specific logics and models.
  \item We turn consistency complexity into a \emph{measurable} property through rigid and generic formalization, by an encoding into Isabelle/HOL via the Featherweight OCL framework.
  \item We identify and analyze key dimensions of consistency complexity using a working example, focusing on proof obligations and logical structure.
  \item We detail the formal encoding into Isabelle/HOL via Featherweight OCL and the analysis in a case study about a realistic car braking system.
  \item We reflect on consistency management through formal verification and highlight limitations and the potential of proof complexity to guide modeling.
\end{itemize}

Our contribution is a proof of concept of a generic nature that lays the groundwork for a systematic approach to consistency analysis grounded in formal reasoning. It shows how early formalization can yield actionable insight into the feasibility and cost of consistency checking. Such analyses can help guide modeling decisions by functional adequacy and the formal tractability of the constraints that they induce.

\section{Foundations}
\label{sec:foundations}

In the following, we describe the concern of model consistency as a central goal in systems and software engineering using the standardized language OCL, and the entailed complexity challenges in modeling.
Moreover, we give the implications for a rigid formal embedding based on our generic notion of correspondence and coextension, mechanized in the generic theorem prover Isabelle/HOL by using the formal framework Featherweight OCL.

\subsection{Model Consistency}

Model consistency is a fundamental concern in model-driven and model-based engineering. 
At an abstract level, consistency boils down to a relation: models are either consistent or not~\citep{pascual_formal_2025}.
More practically, \emph{consistency} means that two or more related models, e.g., connected through refinement, projection, or cross-domain mappings, do not contradict each other
\begin{newcontentenv}
with respect to an explicitly declared correspondence between them.
Consistency in this sense is a necessary, but not sufficient, condition for the models' \emph{joint realizability}~\citep{bowman_formal_2002}: violating the declared correspondence rules out realization, but satisfying it does not guarantee realizability, since the latter would additionally require a closed, shared realization semantics relating every observable of the models, not only those covered by the stated correspondence.
Refinement, projection, and cross-domain mapping are not interchangeable instances of a single relation; they form a family of distinct, typed relations between models, and each induces a different consistency obligation. Refinement obliges a more concrete model to preserve every property already established by the model it refines; projection obliges a derived view to agree with its source model only on the properties it exposes; cross-domain mapping, the relation we study in the remainder of this article, obliges two independently constructed models to agree on the elements that are explicitly declared, via a correspondence relation (\cref{sec:dimensions}), to represent the same conceptual entity. We do not further examine refinement or projection in this work.
Furthermore, we generally assume a \emph{white-box} setting: the related models, their internal elements, and their correspondence relation are all fully inspectable when checking consistency. This does not need to hold in cross-organizational settings, e.g., between a car manufacturer and a supplier, where intellectual-property, security, or governance constraints may limit what either party can inspect of the other's model. While our generic formal notions can be easily instrumented for a \emph{grey-box} setting where parts of the model are not inspectable, we do not explicitly address such settings here, but discuss the implications of relaxing this assumption in \cref{sec:discussion}.
\end{newcontentenv}
There are various approaches in model-based engineering to specify consistency relations~\citep{Klare2021Vitruv, bowman_formal_2002,finkelstein_foolish_2000,lucas_systematic_2009,Stevens2020ConsistencyNetworkModels}.
However, practical encoding of consistency often relies on formal specifications in an appropriate language, for example, in the Object Constraint Language~(OCL)~\citep{ObjectConstraintLanguage2014} or in model transformation languages via consistency-preservation rules~\citep{czarneckiFeaturebasedSurveyModel2006}.
The choice of language influences the expressiveness and complexity of the consistency conditions. In this work, we use OCL for our examples, as it offers a concise and standardized way to express model constraints.

In the literature, there are more refined notions of consistency, for instance, describing gradual or temporal consistency (see \cref{sec:relatedwork}).
However, we focus on a simple setting for clear detection and analysis of consistency violations.

\subsection{Complexity in Modeling}\label{sec:ModelConsistency}

To analyze the complexity of consistency specifications, we need a measurable notion of complexity for models and their relationships. In software engineering, one widely used structural indicator is \emph{size}. Albeit a coarse metric, size correlates with understandability and maintainability~\citep{lange_model_2006}. This principle carries over to modeling, where size (e.g., amount of elements, expressions, or constraints) is often a proxy for complexity.
\begin{newcontentenv}
More recent work extends this size-based perspective with dedicated structural complexity metrics for UML class diagrams and state machines~\citep{masmali_comprehensive_2020} and for SysML models in model-based systems engineering~\citep{bhatnager_measuring_2025}.
\end{newcontentenv}

A key distinction lies between \emph{essential} and \emph{accidental} complexity~\citep{brooks_NoSilverBullet_1986,atkinsonReducingAccidentalComplexity2008}. Essential complexity stems from the inherent difficulty of the domain or specification task. Accidental complexity arises from limitations of modeling tools, languages, or processes. In our setting, consistency specifications may include both complexity that is justified by the semantics of the connected domains and complexity that could be reduced by better abstractions or tooling.

More sophisticated metrics are, e.g., McCabe's cyclomatic complexity~\citep{mccabe_complexity_1976} or Halstead's effort metrics~\citep{halstead_elements_1977}.
\begin{newcontentenv}
These classical metrics remain subject to ongoing empirical scrutiny; recent work, for instance, finds that no single one of them fully captures the complexity that developers experience, and complements them with cognitively grounded measurements~\citep{gao_complementarity_2025}.
\end{newcontentenv}
However, we focus on size-based measures as a practical and implementation-independent first approximation that enables general reasoning about the difficulty of understanding and maintaining consistency specifications.

\subsection{Isabelle/HOL and Featherweight OCL}
\label{subsec:foundations:isabelle}

To analyze requirements using formal verification, they must be expressed as precise logical specifications. These logical formulas are meant to encode informally stated requirements. In our case, the requirement is model consistency. Therefore, we need to formally encode the description of models and their consistency relations over a given collection of models. The question here is not only how to check consistency, but also how to formalize it in the first place, such that verification reflects the modeling semantics rather than the artifacts of the encoding.

Since we express the consistency specifications in OCL, we need a translation of OCL into some logic that is suitable for formal verification. Many approaches translate OCL into first-order logic~(FOL)~\citep{beckert_translating_2002,clavel_checking_2009,demuth_model_2009}, see~\citet{rajicS24} for a complete survey. These encodings are typically optimized for specific tasks, such as deductive software verification with \KeY{}~\citep{key}, or unsatisfiability checking or extraction of SQL statements to exploit the semi-decidability of first-order logic~\citep{clavel_checking_2009}. In contrast, \emph{Featherweight OCL}~\citep{Featherweight_OCL-AFP} provides a shallow embedding of OCL into the generic theorem prover Isabelle's native Higher-Order Logic~(HOL)~\citep{nipkow2002isabelle} instead of formalizing and rebuilding OCL from the ground up~\citep{steimannCG2023}.
Isabelle/HOL provides a generic infrastructure for implementing deductive systems in higher-order logics~(HOL) and supports structured, human-readable, and machine-checked correctness proofs.
HOL supports definitions of very expressive, rigorous, and general theorems that are re-checked and confirmed by Isabelle through a small and well-established trusted logical foundation.
\begin{newcontentenv}
Isabelle provides a generic inference system for any object-logic that conforms to the natural deduction view.
From the perspective of generic natural deduction, there is nothing special about HOL's logical connectives, and only the resulting reasoning principles are relevant, similar to set-theory operators, lattice theory, topology, or any other developed theory as object logic.
Any object-logic inferences are internalized as formulae over generic functions, generic universal quantification, generic implication, and combinations of such statements by higher-order unification.
\end{newcontentenv}
Featherweight~OCL builds on top of Isabelle by providing a shallow embedding of a substantial fragment of the OCL~standard into HOL.
\begin{newcontentenv}
In a \emph{shallow} embedding, each OCL construct is defined directly as a term of the host logic itself, rather than as a node of a separate abstract syntax equipped with its own interpretation function, as a \emph{deep} embedding would require. Concretely, an OCL expression is, after translation, simply a HOL term: there is no explicit evaluator or interpreter that mediates between OCL syntax and its meaning, unlike, e.g., FOL-based encodings that first translate OCL into a distinct logical representation. This is precisely what lets us later freely mingle OCL notation with Isabelle's own metalogic (\cref{sec:formal}): since an OCL expression and its HOL counterpart coincide, ordinary Isabelle proof tactics apply to it directly, without first unfolding through an interpreter.
\end{newcontentenv}
Rather than translating OCL into a different logical paradigm, it preserves OCL's semantic structure within Isabelle's logic.
This design choice by Featherweight~OCL, originally designed to clarify ambiguities in the OCL~standard~\citep{brucker_issues_2006} allows for a native formalization and verification of UML~models and OCL~constraints that closely mirrors their original form and makes them explicit in theorems and proofs.

Having formalized consistency specification, the realization of such properties on a concrete set of models can be verified using various techniques: from model checking~\citep{mc2018} and abstract interpretation~\citep{cousotC77} to contract-based reasoning~\citep{meyer92}, or interactive theorem proving~\citep{paulson89}. Since Featherweight~OCL is deeply linked to Isabelle/HOL, we propose to employ interactive theorem proving, e.g., using Isabelle/HOL for the verification task and provide exemplary proof sketches.
This choice directly supports our objective: the OCL constraints introduced in \cref{sec:dimensions} translate the generic formal notions of correspondence and coextension in \cref{sec:coextension} closely into their specific and typed formal counterparts presented in \cref{sec:formal}. The rigidness of Featherweight~OCL binds us to the official standard of OCL, where more liberal interpretations are often used in software engineering. Moreover, the formal mechanization of Isabelle requires type annotations for operations that are overloaded across OCL collection types but correspond to distinct operators in Featherweight OCL.

\begin{newcontentenv}
\section{Generic Formal Notions of Consistency}
\label{sec:coextension}

For measuring and analyzing model consistency, we first develop a generic formal notion that we can instrument independently of specific logics and models.
We thereby express consistency in our formal embedding for a potential use on various models and in various logical frameworks without relying on specific technology or expressiveness beyond simple set theory.
\end{newcontentenv}

We define two notions required to describe consistency specifications: \emph{correspondence} and \emph{coextension}. Correspondence is a \mapping{1}{1} relationship between model elements that belong to different metamodels. It expresses that these elements represent the same, or parts of the same, conceptual entity within a shared semantic space for the purpose of checking their consistency. 
Given a correspondence relation, we use the term \emph{coextension} to denote the induced relation on metamodel elements, i.e., the set of instances that correspond to a given element with respect to consistency. We denote coextension by the $\sim$ symbol. We also use $\sim$ to denote the query operator that, for a given model element, returns its coextending elements. Coextension means that metamodel elements overlap semantically, i.e., share a semantic space where instances represent the same, or parts of the same, original~\citep{stachowiak_Allgemeine_1973}.
\begin{newcontentenv}
We view this operator as part of the specification of cross-model consistency.
We deliberately separate this \emph{semantic overlap} relation, i.e., which elements must agree, from the \emph{synchronization policy}, i.e., how agreement is restored once one of the coextending elements changes. The two are easily conflated because coextending elements are, in practice, rarely changeable in isolation: a change to one typically requires a corresponding change to the other to maintain consistency. However, they concern different problems. In this paper, we abstract over the synchronization policy and consider only the static question of whether a given pair of models is consistent at a fixed point in time. We do not model change propagation, which is a common source of transient inconsistency in practice~\citep{finkelstein_inconsistency_1994}, and leave its interaction with the dimensions studied here to future work.
This abstraction deliberately hides the concrete implementation of correspondences, such as the use of identifiers or trace links, to reduce specification complexity. For our purposes, the coextension operator can be understood as a binary function defined over the given correspondence relation.

We hence obtain logical constraints as a means of abstraction for arbitrary levels of refinement in our embedding with the aim of handling arbitrary dimensions of complexity.
The motivation behind this choice is that the coextension relation is the only restriction between the elements of the correspondence set, such that everything else can be shaped by the systems or model engineer.

Formally, e.g., a correspondence set $s = \{(p,q),(q,p)\}$ of the two components $p$ and $q$ induces
a simple boolean coextension relation $\sim_s$ that contains exactly the elements of the set $s$ and hence defines a consistency constraint directed both from the component $p$ to the component $q$ and from the component $q$ to the component $p$.
By containing both the pair $(p,q)$ and the pair $(q,p)$, the coextension relation becomes symmetric, whereas if we included only one of the pairs, this consistency constraint would be asymmetric and only hold in one direction.
Consider one system represented by the component $p$ and another system by the component $q$ that we both want to keep consistent or analyze their consistency.
In case the correspondence has no more information than this, each component may internally be of an arbitrary nature of an arbitrary complexity, but the coextension relation is agnostic to the component's inner nature.
The more structure of the components we incorporate in the correspondence set, the richer the semantics of their embedded consistency.

In the following, we bring these generic notions to model-based engineering and develop a formal embedding for a comprehensive case study implemented in the generic theorem prover Isabelle/HOL on the exemplary basis of the well-known specification language OCL.

Note that, while we generally assume a white-box setting in our implementation and case study, the generic notions above also allow an instrumentation for a formal embedding in a grey-box setting where parts of the model may be unavailable.
In such a setting, parts of the formalization and analysis are, for instance, incumbent on the specific intellectual property holder.
Furthermore, while our notion is also agnostic to the origin of the formalized restrictions as long as they can be reflected in the described notion of correspondence, we focus on inter-model constraints.
For capturing further restrictions, e.g., based on technological incompatibilities, more logical restrictions can be added.
\end{newcontentenv}

\section{Dimensions for the Complexity of Consistency}
\label{sec:dimensions}

\newcommand{\me}[1]{\emph{#1}}
\tikzset{
  tikzuml class style/.append style={minimum height=1pt,inner ysep=0pt,text depth=2pt}
}

Developing systems requires understanding the domain in which the system will be used, often through the means of appropriate abstraction.
Modeling allows for the construction of such abstractions, typically by refining models over time. When multiple organizations collaborate on a system, each organization defines and refines their own metamodels in order to describe the organization's own excerpt of the domain of the developed system. These metamodels define structural elements---metamodel elements---representing the system's concepts. When some of these concepts overlap, the associated metamodel elements are duplicated across organizations.

\begin{figure}
    \centering
    \includegraphics{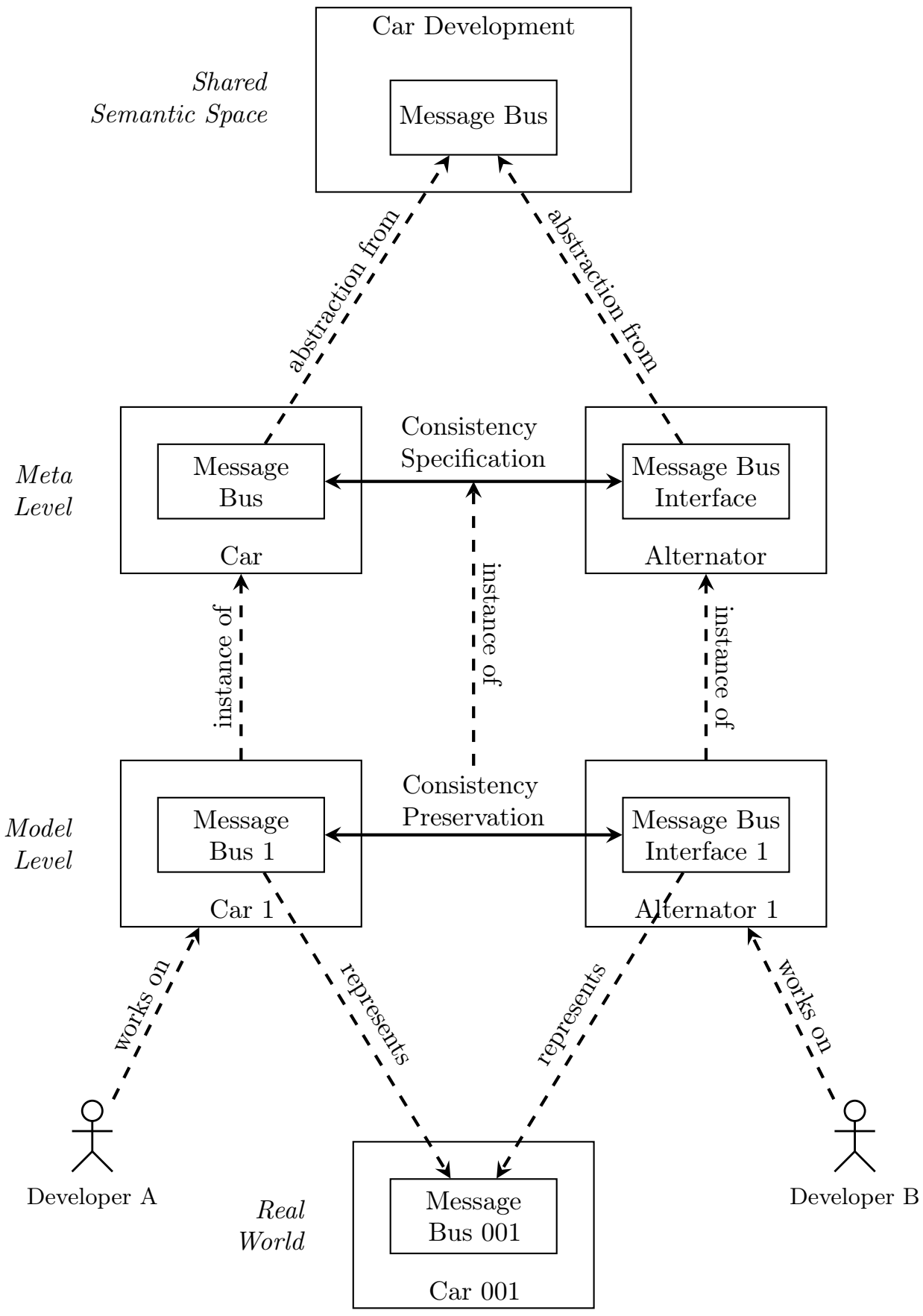}
    \caption{
        Process of collaboratively developing a car with two organizations, \compone and \comptwo, each having their own metamodels and models, while sharing a common semantic space for consistency. The metamodel elements \me{Abstract Message Bus} and \me{Message Bus Interface} are abstracted to the shared semantic element \me{Message Bus} that is used to define a consistency specification between the two metamodel elements. The metamodels are then instantiated to create specific models, \me{Car 1} and \me{Light Machine 1}, each containing instances of the message bus concepts.
    }
    \label{fig:process}
\end{figure}

In this section, we introduce an example of a car that is collaboratively developed by two organizations: \compone and \comptwo. The two organizations model a message bus for communication between the car's components, but their representations may vary in the levels of detail. The message bus is an example of a metamodel element. The overlap between the two metamodels needs to be managed and kept consistent via explicit consistency specifications. \newcontent{The process of establishing the consistency specifications is illustrated in \cref{fig:process}.}
Our example illustrates such model refinements and the resulting overlaps, with the stated aim of discussing and assessing the overlaps' associated complexity.

We use these examples to address the first challenge: assessing consistency and the factors or dimensions that contribute to its complexity.
We restrict our study to the technical space of the consistency specifications, leaving out the cognitive difficulty of creating models and the intrinsic complexity of the modeling process.

In the running example of \cref{fig:process}, the metamodel elements \me{Abstract Message Bus} (on the side of \compone) and \me{Message Bus Interface} (on the side of \comptwo) are in a \mapping{1}{1} correspondence, as both abstract the same conceptual message bus in the shared semantic space. At the model level, however, this correspondence induces a coextension relation between concrete instances. For instance, the message bus instance \me{Message Bus 1} in model \me{Car~1} may coextend with one or more message bus interface instances in \me{Light Machine~1}, depending on how the supplier refines their model. The coextension operator $\sim$ abstracts over these realizations and allows consistency specifications to range over all such corresponding instances without committing to a particular implementation of the correspondence.

\hyphenation{Con-sis-ten-cy}

In the following, we use the running example of a collaboratively developed car to explore the key dimensions of our intuitive notion of complexity in the context of consistency.
It is not our aim to cover all possible dimensions of complexity of consistency, since many of these actually emerge from the complexity of the domain.
Instead, we lay our focus on those dimensions which we regard as intrinsic to developing a system with multiple metamodels.

\subsection{Arity of the Consistency Specification}\label{subsec:arity}
The \compone and the \comptwo start with a trivial model of a car that consists only of the car itself, with no further elements, as illustrated in \cref{fig:exampleone_1_to_1}.
The notion of consistency introduced by this state of the example is the identity matching of metamodel elements in both models.

\begin{figure}
    \centering
    \begin{tikzpicture}
    \node at (-2, 9.5) {\compone};
    \node at (2, 9.5) {\comptwo};
    \umlclass[x=-2, y=8.5, alias=Product1, type=abstract]{Car}{}{}
    \umlclass[x=2, y=8.5, alias=Product2, type=abstract]{Car}{}{}
    \draw[dotted] (0, 10) -- (0, 7.5);
\end{tikzpicture}
    \caption{The \compone and \comptwo both want to build the same car, thus their modeling starts with the most basic abstraction, i.e., a \me{Car}.}
    \label{fig:exampleone_1_to_1}
\end{figure}
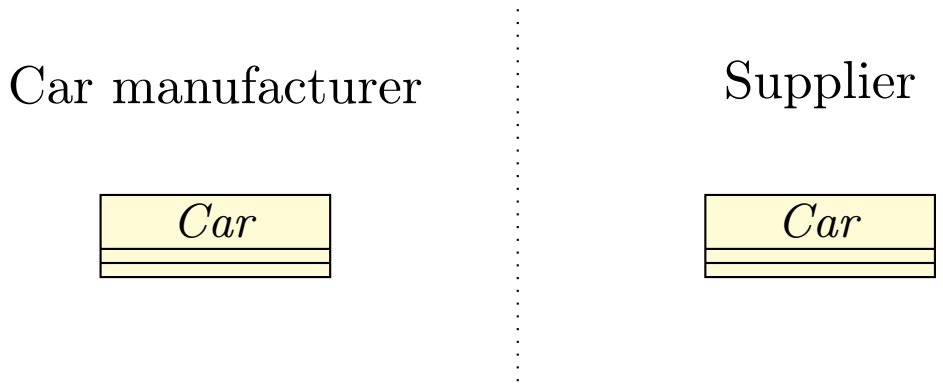

\begin{figure}
    \centering
        \begin{tikzpicture}
    \node at (-2, 9.5) {\compone};
    \node at (2, 9.5) {\comptwo};
    \umlclass[x=-2, y=8.5, alias=Product1, type=abstract]{Car}{+VIN: String}{}
    \umlclass[x=2, y=8.5, alias=Product2, type=abstract]{Car}{+VIN: String}{}
    \draw[dotted] (0, 10) -- (0, 7.5);
\end{tikzpicture}
    \caption{\me{Car}s with structural features, like \me{VIN}.}
    \label{fig:exampletwo_1_to_1_vin}
\end{figure}
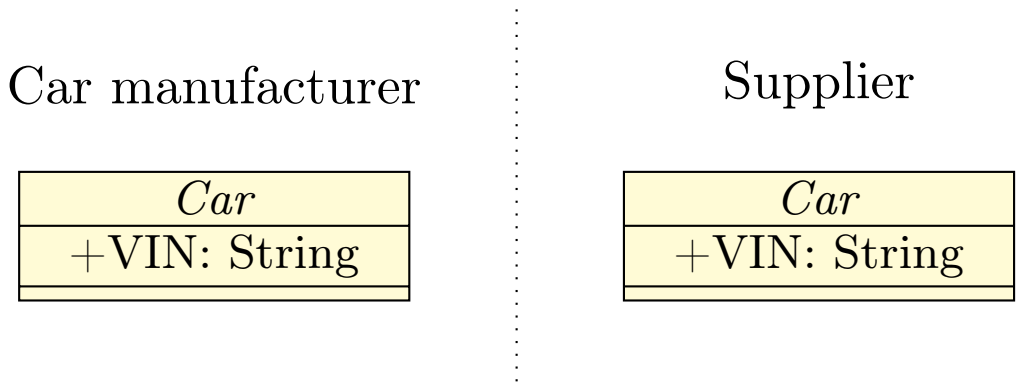

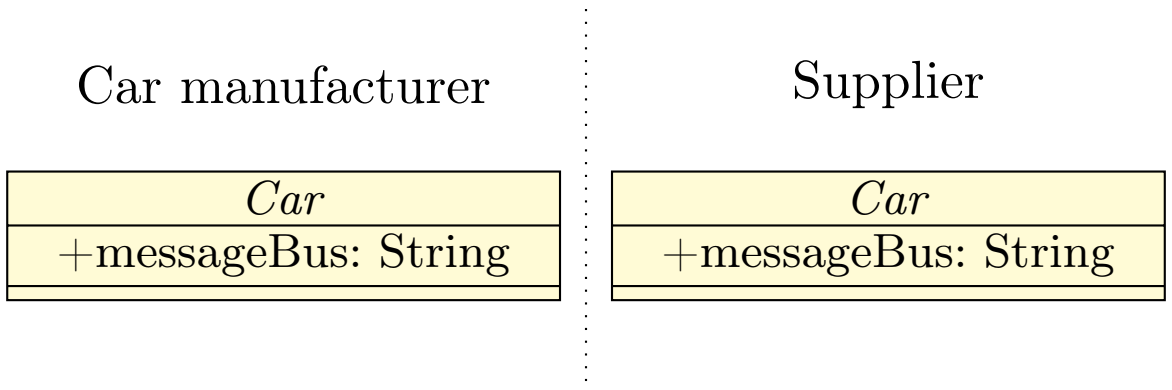
\begin{figure}
    \centering
        \begin{tikzpicture}
    \node at (-2, 9.5) {\compone};
    \node at (2, 9.5) {\comptwo};
    \umlclass[x=-2, y=8.5, alias=Product1, type=abstract]{Car}{+messageBus: String}{}
    \umlclass[x=2, y=8.5, alias=Product2, type=abstract]{Car}{+messageBus: String}{}
    \draw[dotted] (0, 10) -- (0, 7.5);
\end{tikzpicture}
    \caption{The \me{Car} will have components communicating over a \me{messageBus}.}
    \label{fig:exampletwo_1_to_1_attr}
\end{figure}

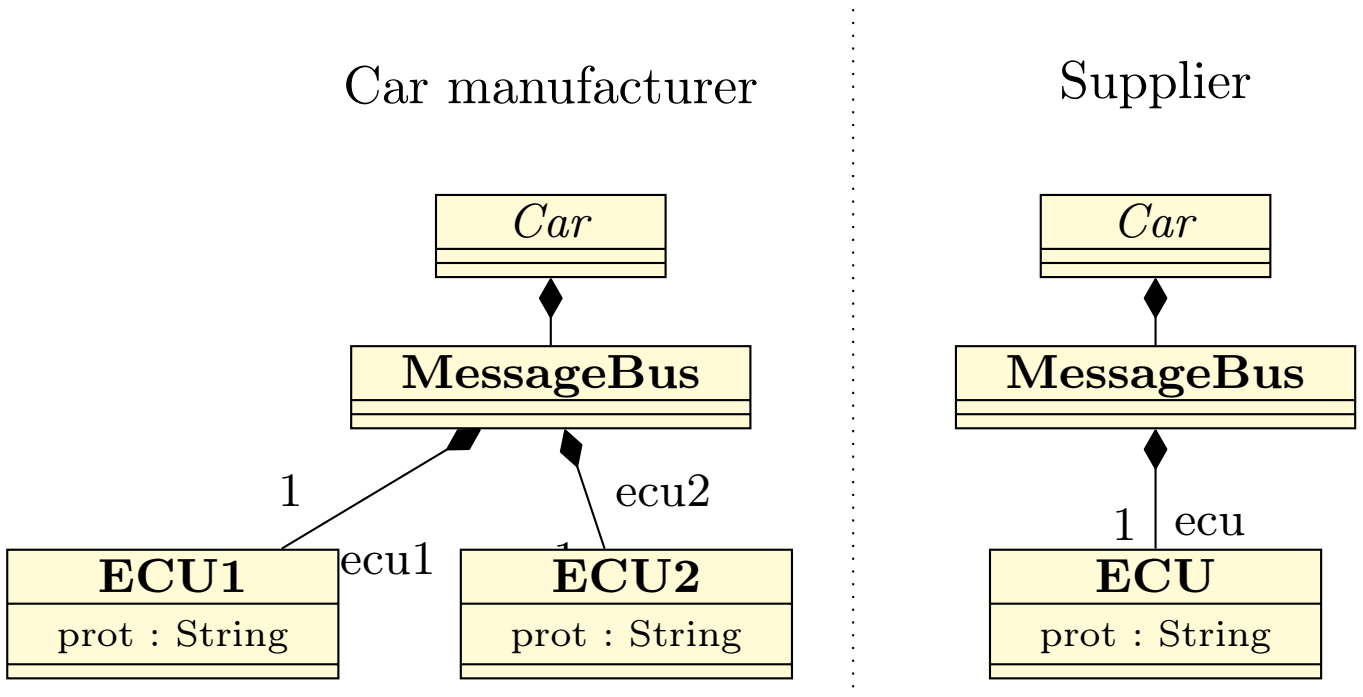
\begin{figure}
    \centering
    \begin{tikzpicture}[]
    \node at (-2, 9.5) {\compone};
    \node at (2, 9.5) {\comptwo};
    \umlclass[x=-2, y=8.5, alias=Product1, type=abstract]{Car}{}{}
    \umlclass[x=2, y=8.5, alias=Product2, type=abstract]{Car}{}{}
    \umlclass[x=-2, y=7.5, alias=MessageBus1]{MessageBus}{}{}
    \umlclass[x=2, y=7.5, alias=MessageBus2]{MessageBus}{}{}
    \umlclass[x=-4.5, y=6, alias=ECU1]{ECU1}{\footnotesize prot : String}{}
    \umlclass[x=-1.5, y=6, alias=ECU2]{ECU2}{\footnotesize prot : String}{}
    \umlclass[x=2, y=6, alias=ECU3]{ECU}{\footnotesize prot : String}{}
    
    \umlcompo[]{Product1}{MessageBus1}
    \umlcompo[]{Product2}{MessageBus2}
    
    \umlcompo[arg2=ecu1,mult2=1]{MessageBus1}{ECU1}
    \umlcompo[arg2=ecu2,mult2=1]{MessageBus1}{ECU2}
    \umlcompo[arg2=ecu,mult2=1]{MessageBus2}{ECU3}
    \draw[dotted] (0, 10) -- (0, 5.5);
\end{tikzpicture}
    \caption{Multiple types of Electronic Control Units (n-1 on meta).}
    \label{fig:examplefour_n_to_1}
\end{figure}

When structural features, such as attributes, are used to identify model elements, we can explicitly encode the coextension operation as the equality of these features.
For \cref{fig:exampletwo_1_to_1_vin}, we can use the attribute \emph{VIN} to distinguish cars from each other. We can also use this attribute to determine the correspondence. If two model elements, instances of cars, from each side of the models, correspond with each other, they have the same value for the \emph{VIN} attribute, hence we refine the equality of the coextension operator. 
This notion of identity matching can be extended to fields and meta-references, as illustrated in \cref{fig:exampletwo_1_to_1_attr} with the \textit{messageBus} as String, and in \cref{fig:examplefour_n_to_1} with an explicit class \textit{MessageBus}.
Both representations of the message bus need to be consistent. For example, they have to share the protocol used, because both the components of \compone and \comptwo use the same physical message bus and cannot communicate with each other if they do not use the same protocol.

While \compone handles the development of the whole car, \comptwo only considers the parts of the car that it supplies to \compone.
In our simplified example from \cref{fig:examplefour_n_to_1}, \compone provides two components that use the message bus, while \comptwo provides only one component.

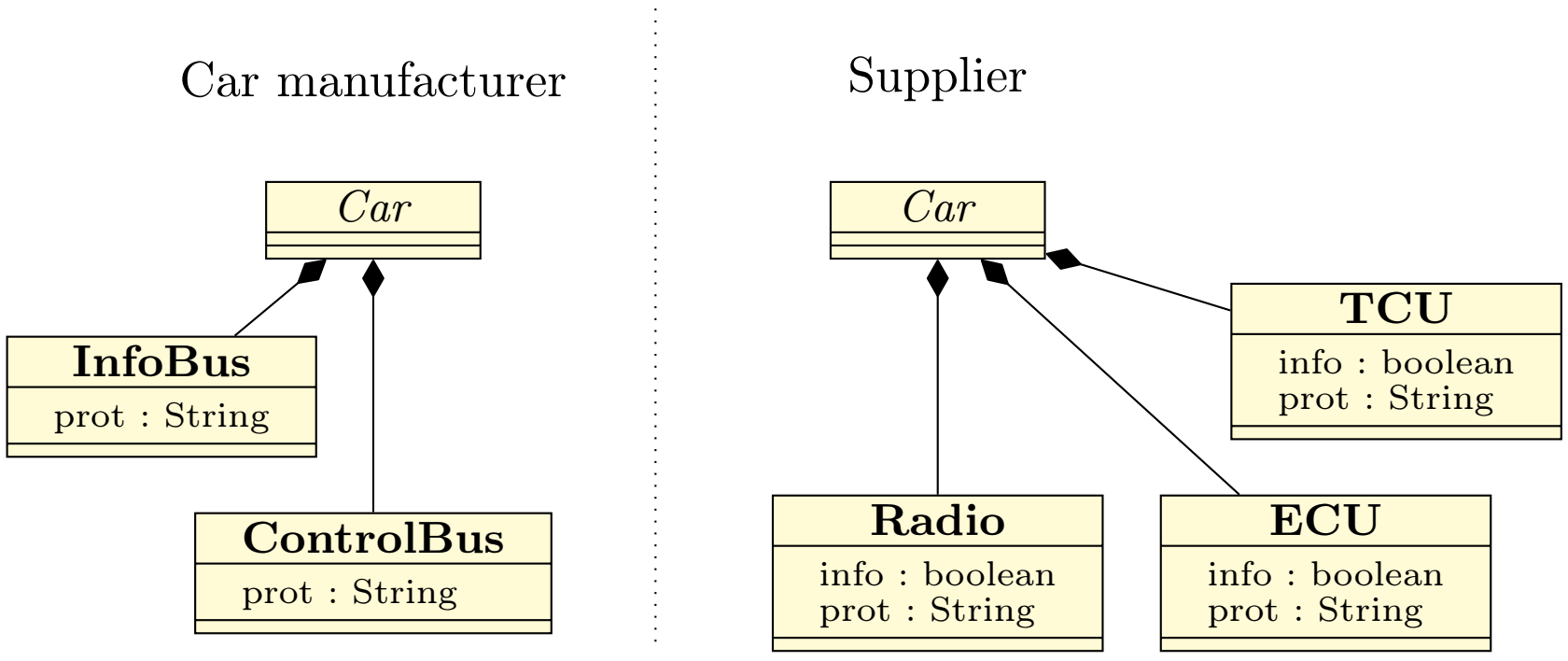
\begin{figure}
    \centering
    \begin{tikzpicture}[]
    \node at (-2, 9.5) {\compone};
    \node at (2, 9.5) {\comptwo};
    \umlclass[x=-2, y=8.5, alias=Product1, type=abstract]{Car}{}{}
    \umlclass[x=2, y=8.5, alias=Product2, type=abstract]{Car}{}{}
    \umlclass[x=-2, y=6, alias=MessageBus11]{ControlBus}{\footnotesize prot : String}{}
    \umlclass[x=-3.5, y=7.25, alias=MessageBus12]{InfoBus}{\footnotesize prot : String}{}
    \umlclass[x=2, y=6, alias=ECU21]{Radio}{\footnotesize info : boolean\\[-1ex]\footnotesize prot : String}{}
    \umlclass[x=4.75, y=6, alias=ECU22]{ECU}{\footnotesize info : boolean\\[-1ex]\footnotesize prot : String}{}
    \umlclass[x=5.25, y=7.5, alias=ECU23]{TCU}{\footnotesize info : boolean\\[-1ex]\footnotesize prot : String}{}
    
    \umlcompo[]{Product1}{MessageBus11}
    \umlcompo[]{Product1}{MessageBus12}
    
    \umlcompo[]{Product2}{ECU21}
    \umlcompo[]{Product2}{ECU22}
    \umlcompo[]{Product2}{ECU23}
    \draw[dotted] (0, 10) -- (0, 5.5);
\end{tikzpicture}
    \caption{Multiple Buses and Units (n-m on meta).}
    \label{fig:examplefour_n_to_m}
\end{figure}

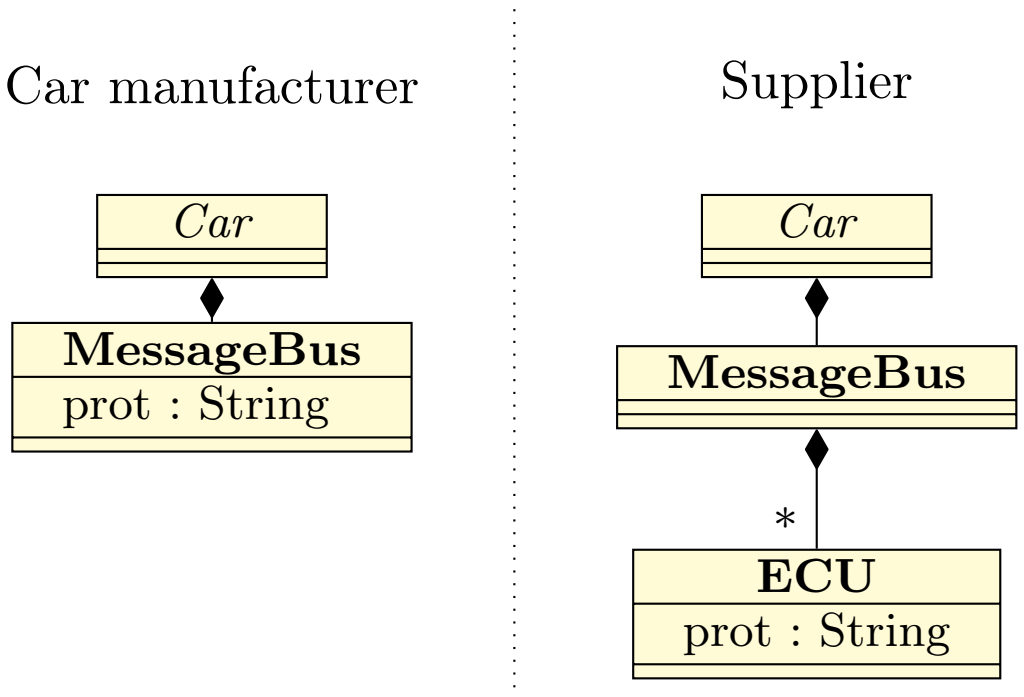
\begin{figure}
    \centering
    \begin{tikzpicture}
    \node at (-2, 9.5) {\compone};
    \node at (2, 9.5) {\comptwo};
    \umlclass[x=-2, y=8.5, alias=Product1, type=abstract]{Car}{}{}
    \umlclass[x=2, y=8.5, alias=Product2, type=abstract]{Car}{}{}
    \umlclass[x=-2, y=7.5, alias=MessageBus1]{MessageBus}{prot : String}{}
    \umlclass[x=2, y=7.5, alias=MessageBus2]{MessageBus}{}{}
    \umlclass[x=2, y=6, alias=ECU1]{ECU}{prot : String}{}
    \umlcompo[]{Product1}{MessageBus1}
    \umlcompo[]{Product2}{MessageBus2}
    \umlcompo[mult2=*]{MessageBus2}{ECU1}
    \draw[dotted] (0, 10) -- (0, 5.5);
\end{tikzpicture}
    \caption{The \me{MessageBus} is modeled explicitly, as it is too complex to be described by a simple type like String (1-1 on meta, 1-n on model).}
    \label{fig:examplethree_n_to_n}
\end{figure}

\compone might not even need to model the \textit{ECUs}, if only \comptwo has access to the \textit{MessageBus} and if the relevant aspects to be modeled are limited to the message bus and its communication protocol, e.g., to provide the correct voltage to the message bus.
This scenario introduces our first dimension of the complexity of consistency: the arity of the mapping induced by a consistency specification.
We already introduced a \mapping{1}{1} mapping between the two \textit{Car} classes, and a \mapping{1}{n} mapping from \textit{ECU} to the classes \textit{ECU1} and \textit{ECU2} in \cref{fig:examplefour_n_to_1}.
The two remaining members of this dimension are an \mapping{n}{1} and an \mapping{n}{m} mapping.
The \mapping{n}{1} mapping is needed to preserve consistency for changes made by \comptwo, or the reverse of changes made by \compone, which require a \mapping{1}{n} mapping.
The remaining \mapping{n}{m} mapping occurs, e.g., if the abstraction levels on both sides differ, as illustrated in \cref{fig:examplefour_n_to_m}.
\begin{newcontentenv}
In this example, the manufacturer only models the communication buses for different purposes, in our case for infotainment devices (\emph{InfoBus}) and control units (\emph{ControlBus}).
On the other hand, the supplier only models the infotainment devices (\emph{Radio}) and control units (\emph{ECU}, \emph{TCU = transmission control unit}).
Whether a device or control unit is meant to be connected to the infotainment or control bus is indicated by the boolean attribute \emph{info}.
In this example, the protocols of the devices and control units must match the protocol of the intended communication bus in the Car manufacturer model, which we can check by comparing the value of the \emph{prot} attribute in both models.
\end{newcontentenv}

These mapping arities live at the metamodel level.
\Cref{fig:examplethree_n_to_n} introduces a \mapping{1}{1} on the metamodel level, i.e., the mapping connects the \textit{MessageBus} on the side of \compone with the metaclass of the \textit{ECU} on the side of \comptwo.
However, this induces a \mapping{1}{n} mapping at the model level, which does not change the complexity of the consistency specification itself, but rather the computation required to determine consistency on specific instances.
\begin{newcontentenv}
We detail questions on the complexity of consistency computation in \cref{subsec:runtime-complexity}.
\end{newcontentenv}

In summary, consistency specifications can involve different numbers of metamodel elements, which leads to the mapping kinds in the arity dimension of complexity:

\begin{itemize}
    \item \mapping{1}{1} mapping
    \item \mapping{n}{1} mapping
    \item \mapping{1}{n} mapping
    \item \mapping{n}{m} mapping
\end{itemize}

While the concrete effect on complexity is hard to assess, we believe a \mapping{2}{2} mapping usually brings less complexity than a \mapping{1000}{1} mapping.
The underlying idea of that heuristic therefore is that the more model elements are involved in the specification, the more complex it is.

\subsection{Extended OCL Consistency Specification}
\label{subsec:folcs}

Having described consistency specifications as relations or mappings between metamodel elements, a more precise formulation is needed toward a formal description. We propose to use OCL extended with a coextension operator, in the following denoted as~\enquote{$\sim$}. This operator is not part of the OCL specification, but it enables consistency specifications via constraints. 
This operator acts as a function that returns a Boolean value which captures whether two elements are in correspondence with each other, that is, whether they need to be kept consistent.

In essence, the \enquote{select($\sim$)} operator hence describes the set of coextended pairs of model elements. The resulting set might be empty if no other model elements coextend with the root element. The resulting set might also contain one or more elements, depending on how many model elements coextend with the root element. Coextension only happens if the elements overlap in a shared semantic space and for the purpose of maintaining consistency between these coextending elements. 
This abstraction allows us to focus on dimensions independently of the concrete consistency rule and the involved elements.
We discuss that influence later in \cref{subsec:runtime-complexity}.
In our example from \cref{fig:exampleone_1_to_1}, we can use the OCL constraint in \cref{ocl:example_invariant_one} to specify a consistency relation between models.

\vspace{1em}
\noindent
\begin{minipage}{\linewidth}
\begin{lstlisting}[language=myOCL, mathescape, label={ocl:example_invariant_one}, caption={\mapping{1}{1} nominal consistency specification}]
context (*@\compone\unskip@*)::Car
inv: (*@\comptwo\unskip@*)::Car.allInstances() 
    -> select(c|c $\sim$ self) 
    -> size() = 1
\end{lstlisting}
\end{minipage}

The context is the \emph{Car} class in the car manufacturer model. The first step in the consistency specification is to query for all instances of the \emph{Car} class in the supplier's model. Then, the specification requires that the size of the corresponding elements in that collection is exactly one. 
This means that there must not be an instance of a \emph{Car} in either model that corresponds with more or less than one other instance of the other model. 
If the \emph{Car} classes in both models have an attribute, for instance, the VIN (Vehicle Identification Number), we can refine our consistency specification to the concrete equality expression in \cref{ocl:example_invariant_two}.

\vspace{1em}
\noindent
\begin{minipage}{\linewidth}
\begin{lstlisting}[language=myOCL, mathescape, label={ocl:example_invariant_two}, caption={ \mapping{1}{1} computed consistency specification}]
context (*@\compone\unskip@*)::Car
inv: (*@\comptwo\unskip@*)::Car.allInstances() 
    -> select(c|c.VIN = self.VIN) 
    -> size() = 1
\end{lstlisting}
\end{minipage}

Looking at \cref{fig:examplethree_n_to_n}, we immediately see that the consistency specification becomes more complex when more elements are involved. Indeed, the message bus protocol must be kept consistent with possibly more than one \emph{ECU} instance. We can formulate another OCL expression to specify this consistency (\cref{ocl:example_invariant_three}), with the precondition that all cars and message buses have a unique correspondence.

\vspace{1em}
\noindent
\begin{minipage}{\linewidth}
\begin{lstlisting}[language=myOCL, mathescape, label={ocl:example_invariant_three}, caption={\mapping{1}{n} consistency specification}]
context (*@\compone\unskip@*)::MessageBus
inv: let mb:(*@\comptwo\unskip@*)::MessageBus 
    = self.select($\sim$) in mb.ecu 
    -> forAll(e|e.prot = self.prot)
\end{lstlisting}
\end{minipage}

In some situations (\cref{ocl:example_invariant_six}), we have to rely on nominal correspondence instead of relying on structural or behavioral observations. The following constraint states that each ECU on a message bus must have a corresponding ECU on the opposite side of the model. In this example, the ECU instances do not have an attribute \emph{prot} to infer their consistency relation. 

\vspace{1em}
\noindent
\begin{minipage}{\linewidth}
\begin{lstlisting}[language=myOCL, mathescape, label={ocl:example_invariant_six}, caption={\mapping{n}{m} nominal consistency specification}]
context (*@\compone\unskip@*)::MessageBus
inv: self.ecu 
    -> forAll(e|self.select($\sim$).ecu 
    -> exists(f|f $\sim$ e)
\end{lstlisting}
\end{minipage}

It is also possible that we want to keep instances of multiple metaclasses consistent, as shown in \cref{fig:examplefour_n_to_1}. An example of such a consistency specification is provided by the OCL constraint in \cref{ocl:example_invariant_seven}.

\vspace{1em}
\noindent
\begin{minipage}{\linewidth}
\begin{lstlisting}[language=myOCL, mathescape, label={ocl:example_invariant_seven}, caption={Metaclass consistency specification for the example in \cref{fig:examplefour_n_to_1}}]
context (*@\compone\unskip@*)::MessageBus
inv: self.ecu1.prot = self.ecu2.prot and
     self.ecu1.prot = self.select($\sim$).ecu.prot
\end{lstlisting}
\end{minipage}

\subsection{Complexity of the Computation}
\label{subsec:runtime-complexity}

So far, we have introduced computationally rather simple mappings of String or object identity for our coextension operator that serve to concretize correspondences if needed.
Going beyond that assumption, the consistency specification may further include some computations written in a Turing-complete language or be expressed by a logical formula.
Then, we additionally gain a notion of complexity based on the computation that is needed to express the consistency specification.
This computation includes the computation of the values that have to be consistent, e.g., for \textit{MessageBus}, the consistency specification may also include a simulation for assessing whether it can handle the components or might get overloaded.
This computation is part of the consistency specification and does not influence the complexity of the coextension operator, but it is needed in addition to its complexity.
Similarly, the computation of a value may include multiple other values, where the boundary to the arity of the mapping becomes more blurry.
On the one hand, the arity of the mapping has an influence, but on the other hand, the function used to combine the values also has an influence on the complexity of the computation.
This is illustrated in \cref{lis:simulate} with the method \enquote{simulate} that takes a set of \textit{ECU}s, both from the message bus itself and from corresponding message buses, as input and returns a Boolean value that indicates whether the \textit{ECU}s can use the message bus or overload it.
This value is then compared against the Boolean field \textit{MessageBus::overloaded}, which indicates whether the message bus is overloaded.
Depending on the use case, it might be acceptable to have an overloaded message bus, where it is up to the developer how to react in the case when an inconsistency between the field value and the simulation result occurs.
The complexity of the computation is, in the example from \cref{lis:simulate}, the computation of the simulation and the coextension.
In general, the complexity of the computation is connected to the complexity of the constructs of the language, e.g., the complexity of OCL~\citep{franconiMORT19}.

\vspace{1em}
\noindent
\begin{minipage}{\linewidth}
\begin{lstlisting}[language=myOCL, mathescape, label=lis:simulate, caption={Non-breakable consistency specification with external computation}]
context (*@\compone\unskip@*)::MessageBus
inv: simulate(self.ecu, self.select($\sim$).ecu) 
    <> self.overloaded
\end{lstlisting}
\end{minipage}

Therefore, the overall complexity of the consistency specification also depends on the complexity of the computation as part of the consistency specification.
\begin{newcontentenv}
Concerning the coextension operators exclusively, we can determine their computational complexity in the $\mathcal{O}$ notation, under the naive evaluation strategy used throughout this article, i.e., enumerating \lstinline|allInstances()| and filtering with \lstinline|select|, without an index, cache, or incrementally maintained structure over the correspondence relation. Under a different evaluation strategy, e.g., one backed by an index from elements to their coextending elements, the following figures would not apply; we return to this assumption in \cref{sec:discussion}.
We first consider the cost of evaluating the $\sim$ predicate itself on a single pair of elements: for a nominal correspondence, e.g., a precomputed pairing such as the one we use in \cref{sec:formal}, and for a structural correspondence based on attribute equality, e.g., the \emph{VIN} comparison, this test is $\mathcal{O}(1)$ once both elements are given.
However, the consistency specifications in \crefrange{ocl:example_invariant_one}{ocl:example_invariant_six} do not merely test one given pair: they enumerate a whole collection via \lstinline|allInstances()| and filter it via \lstinline|select|($\sim$). As specified, this enumeration dominates the per-pair test cost. Hence, evaluating the \mapping{1}{1} invariant of \cref{ocl:example_invariant_one} or \cref{ocl:example_invariant_two} is $\mathcal{O}(n)$ regardless of whether $\sim$ itself is nominal or structural, where \emph{n} is the number of elements in the enumerated \comptwo model collection. An index over the correspondence relation would remove this enumeration and reduce the nominal case to $\mathcal{O}(1)$, but we do not assume such an index is available.
Under the same enumeration-based evaluation strategy, the \mapping{1}{n} mapping in \cref{ocl:example_invariant_three} first resolves the single corresponding \lstinline|MessageBus| via \lstinline|self.select($\sim$)|, which costs the same $\mathcal{O}(k)$ enumeration as above, where $k$ is the number of \comptwo model instances of that type, and then checks $n$ elements of its \lstinline|ecu| association against \lstinline|self.prot|. This yields $\mathcal{O}(k+n)$ overall, which is $\mathcal{O}(n)$ whenever $k$ does not dominate $n$, e.g., if the number of message buses is small relative to the number of ECUs.
The \mapping{n}{m} mapping in \cref{ocl:example_invariant_six} evaluates \lstinline|self.select($\sim$)| once for each of the $n$ elements of \lstinline|self.ecu|, since the naive strategy does not cache this loop-invariant value across iterations; each such call costs $\mathcal{O}(k)$, and the subsequent \lstinline|exists| check over its $m$ \lstinline|ecu| elements costs a further $\mathcal{O}(m)$ using the $\mathcal{O}(1)$ pairwise test from above. This yields $\mathcal{O}(n \cdot (k+m))$ overall, which coincides with $\mathcal{O}(n \cdot m)$ once $k$ is hoisted out of the loop, or whenever $k$ does not dominate $m$; this is $\mathcal{O}(n^2)$ if we further assume that the number of elements is the same across models. As throughout this subsection, these figures characterize the specification's structure under a fixed, naive evaluation strategy, not an intrinsic property of the coextension relation itself.
\end{newcontentenv}

\subsection{Compositional Complexity}
\label{subsec:compositional-complexity}

The arity and computation complexity are properties of a given consistency specification. However, a consistency specification might also be decomposed into several simpler consistency specifications.
In the example with the message bus scenario, the consistency specification stating that all connected components must use the same message bus protocol can be broken down into individual consistency specifications, each ensuring that a single component conforms to the protocol. From an arity perspective, this transformation replaces one \mapping{1}{n} to \(n\) \mapping{1}{1} mappings.
A similar principle applies to the complexity of computation. Independent parts of the computation might allow for breaking down the specification such that each one compares sub-aggregations.

Still, not all consistency specifications can be decomposed in this way. Some constraints are inherently non-decomposable because breaking them down would alter their semantics and lead to incorrect verification results. For instance, consider the consistency specification based on the simulation of all the \textit{ECU}s to ensure that they do not overload the message bus when operating simultaneously.
If this specification is split such that each \textit{ECU} is simulated in isolation, it would fail to capture the cumulative effect of multiple ECUs using the message bus at the same time.
This type of non-breakable consistency specification occurs when the specification depends on global properties that cannot be meaningfully divided into independent subproblems. In this example, combining the simulation results for each \textit{ECU} separately does not yield the result of the simulation with all \textit{ECU}s.

Lastly, breaking down a consistency specification does not necessarily reduce overall complexity. Whereas usually fewer metamodel elements are involved, we might lose easily accessible information that is costly to recompute for the consistency specification. 
In summary, to enable the decomposition of a consistency specification, we need a decomposition operation that inherently includes its composed state, e.g., splitting an equation into equal sub-equations also results in the equality of the whole equation.

\section{Influence of Complexity Dimensions on Proofs}
\label{sec:formal}

We now want to illustrate how the consistency specifications from the previous section can be employed in formal proofs, which establish that a given set of models satisfies the declared correspondence. As discussed in \cref{sec:foundations}, this is a necessary, but not by itself sufficient, condition for the system to be realized.
In order to showcase the associated proof complexity, we outline proofs for illustrative examples, but do not limit our expressiveness.
As discussed in \cref{sec:intro}, we use Featherweight~OCL with the generic interactive theorem prover Isabelle/HOL. This allows for rigorous and structured proofs in a logic that is both strong and generic, with as few assumptions as possible. Hence, the following observations can be easily instrumented for other object logics and are thus of a general and structural nature based on the metamodel elements and consistency notions at hand.
As such, our observations are also expected to hold similarly, e.g, for simpler and more specific embeddings in Isabelle/HOL~\citep{ali_accessible_2007} or in the Rocq prover~\citep{shengZY19}.

Formally verifying that a consistency specification holds means demonstrating, via rigorous proof, that a set of models adheres to a formally stated consistency requirement.
The burden of proof entails providing a complete mathematical argument that the specification is met by the model instances. Once the formal proof is derived, it comprises a chain of instructions in a dedicated proof language, such that a theorem prover can check whether the consecutive application terminates as a complete proof. Many formal proof frameworks bear strong similarities with source code written in a programming language with internal structure and logical dependencies~\citep{0001K16}. Indeed, similar to object-oriented code being split into classes with methods and possible inheritance, formal proof frameworks are structured in theory modules with definitions, theorems, and possibly theory imports. While it is hard to make precise statements about the real complexity of a proof, applying metrics such as lines of codes (LoCs), depth of function calls, or cyclomatic complexity to proof frameworks already allows approximating their complexity.

We can leverage these proof-based metrics to assess and compare the complexity of different consistency specifications. More precisely, we describe how the complexity of the proof relates to the various dimensions of complexity presented in \cref{sec:dimensions}. First, we discuss how to formalize consistency on models on the example of the proof framework Featherweight OCL within the theorem prover Isabelle/HOL. Second, we show how this transfers to the structure of the respective formal proofs. Third, we discuss the resulting proof complexity.

\subsection{Formalizing Consistency via Coextension on Models}

To formally establish consistency between models, we first need to define a formal consistency relation that spans multiple metamodels, but that can also be evaluated at the level of individual elements. The difficulty lies in the granularity of the relation. In the simplest case, checking consistency reduces to comparing primitive type values (e.g., \texttt{String} or \texttt{Integer}) of the corresponding elements. However, coarser consistency notions may simply require agreement on the number of instances of a given type. Besides, no intrinsic comparison may exist, e.g., for abstract model elements that are not represented by a primitive value. Typical cases involve elements whose structure is too complex or that are only described by informal domain knowledge. In such cases, consistency must rely on an a~priori correspondence that indicates which elements represent the same conceptual entity.

Therefore, we assume a predefined correspondence relation between model elements. As in \cref{sec:coextension}, we write the induced coextension operation as $\sim$ in order to query the correspondence relations between model elements across different models and metamodels. In particular, \(a\) and \(b\) in the expression \(a \sim b\) belong to different metamodels. This immediately raises a technical issue since standard OCL expressions only range over a single model and cannot directly express cross-model properties.

Our solution is to interpret the various models as disjoint parts of a single larger universe. Moreover, we ensure that elements from different metamodels remain type-separated by omitting the shared \lstinline|OclAny| supertype from the standard top type of the OCL~type hierarchy. The coextension operator then acts as the only bridge between these universes in order to provide controlled means to express cross (meta)model relations such as consistency.
In Isabelle/HOL, we implement the coextension operator $\sim$ as an overloaded constant that can be used with any expression of the overloading type that is associated with the different metamodels. For example, two different metamodels that represent cars may relate their \lstinline|Car| class instances via an a~priori lookup-up table that encodes the following correspondence in Isabelle:

\begin{isabelle}
    \Snippet{definition:correspondencescar}%
    \isanewline\isanewline
    \Snippet{definition:coextcar}
\end{isabelle}

\begin{newcontentenv}
In fact, we will in the following always work with examples which only consider finite heap state, for ease of definitions. Our discussion focuses solely on the complexity of \emph{proving} that a given heap state satisfies an invariant, which will be independent from any concrete heap state we could choose.
\end{newcontentenv}

In \cref{fig:exampleone_1_to_1}, $\sim$ uses only object identities and the correspondence set, since there are no primitive values.
For analyzing the invariant given in \cref{ocl:example_invariant_one}, we rely on the correspondence and coextension introduced above, which provide the set of related \lstinline|Car| instances across the two metamodels.

Moreover, we translate the invariant of \cref{ocl:example_invariant_one} to the following Isabelle/HOL~definition using Featherweight~OCL:

\begin{isabelle}
\Snippet{definition:One-to-Oneinv}
\end{isabelle}

On the surface, only little has changed, i.e., the type annotations are now explicit for operators on collections and OCL's equality relation is written $\triangleq$ to distinguish it from Isabelle/HOL's general equality relation.
The Isabelle proof assistant parses and type-checks this definition, and thereby guarantees that it both is syntactically correct in terms of Featherweight OCL's formalization and that it semantically agrees with the metamodels in \cref{fig:exampletwo_1_to_1_attr}.

As in \cref{ocl:example_invariant_two}, we can also use structural features such as the VINs of \cref{fig:exampletwo_1_to_1_vin} to concretize the coextension operator to a simple check for equality.

\begin{isabelle}
\Snippet{definition:One-to-One-Refinedinv}
\end{isabelle}

To express invariants for larger models, such as in \cref{fig:examplethree_n_to_n}, we need to generalize the coextension relation further, which enables us to work with correspondences on more than just one component. In the example, we can introduce the two distinct concrete operators $\sim_\text{Car}$ and $\sim_\text{MB}$ which consider the correspondence of cars with message buses, respectively. Hence, the bare $\sim$ operator can be used as a polymorphic operator to abstract away from the individual components and thus be available for use in place of either of the concrete operators.

We can now add the invariant on message buses in \cref{ocl:example_invariant_seven}, while still incorporating the invariant from \cref{ocl:example_invariant_one} on cars, as follows:

\begin{isabelle}
\Snippet{definition:One-to-Ninv}
\end{isabelle}

In order to keep the OCL extensions to a minimum, where \cref{ocl:example_invariant_three} uses \lstinline|.select(~)|, we do the same with standard OCL operators plus the $\sim$ coextension.

Overall, we see that only little change is necessary regarding the invariants, in order to handle the meaning of our coextension operator in Featherweight OCL.

Before introducing \cref{ocl:example_invariant_three}, we clarify the semantics of the operation \lstinline|.select(~)|. Rather than testing whether two elements are related by a correspondence, it \emph{collects} all elements that are in coextension with the elements on which it is called by performing a relational navigation across the models.
A naive encoding can be obtained from a combination of \lstinline|.select()| and \lstinline|.allInstances()| that enumerates all instances and filters those that are related by \(\sim\):

\begin{isabelle}
\Snippet{definition:One-to-Ninv}
\end{isabelle}

This example reveals that \lstinline|.select(~)| is not a simple syntactic abbreviation. The construction requires knowledge of the target class name \lstinline|MessageBus2|, since the operator must know over which universe it quantifies. Without this information, the expression would be ill-defined: the correspondence relation alone does not determine which model elements should be considered. Therefore, we treat the coextension as an intrinsically typed operation and introduce a family of concrete \lstinline[mathescape]|.select(~$_{class}$)| operations parameterized by the target class. This makes the quantification domain explicit and ensures well-defined cross-model navigation.

\subsection{Reasoning about Consistency with Isabelle/HOL}

Having defined the invariants, we can now consider what it takes to prove that they hold in a given model, that is, in a given instance of the metamodel of \cref{fig:exampleone_1_to_1}.

Inside Featherweight OCL, such an instance is called a \emph{heap state}, which we denote as $\tau$.
The relation $\tau \models e$ expresses that the OCL expression $e$ will evaluate to \lstinline|True| under the heap state $\tau$.
A heap state captures a specific instantiation of metamodel components and associations.
Since Featherweight OCL is a shallow embedding of OCL into Isabelle/HOL, we can freely mingle OCL notation with Isabelle's own metalogic, without invalidating our semantics.
Using the relation $\models$, an Isabelle proof can directly talk about OCL expressions and prove whether they are satisfied for a given metamodel instance. Hence, we must prove that invariants are satisfied by specific heap states.
Specifically, every instance of a metamodel element must satisfy the appropriate invariant, i.e., we must prove that for an arbitrary instance of the metamodel component $a$ and an invariant $\alpha_\text{inv}$ on $a$, the statement $\tau \models \alpha_\text{inv}(a)$ holds.

\subsection{Complexity of Consistency in Formal Proofs}
\label{subsec:proof_complexity}

In the following, we give \emph{proof outlines} for our consistency theorems. Even though these are not full proofs, they already convey a sense of the dimension of complexity carried over from a generic semantics as in \cref{sec:coextension} into a typed and mechanized formal semantics that is required for formal verification. As a first step, we consider again the invariant in \cref{ocl:example_invariant_two}:

\begin{isabelle}
    \Snippet{lemma:one-to-one-refinedlemma}
\end{isabelle}

This proof is a bit lengthy, but still straightforward to read, as it closely follows the structure of the \mapping{1}{1} mapping. 
\begin{newcontentenv}
As discussed before, our proof is about a concrete heap state \(\tau\) akin to the example defined in the previous section. For our discussion of proof complexity, this is immaterial: even if we were to consider abstract heap states on which we only require a predicate specifying the consistency constraint's intended meaning, the general shape of our subsequent proofs would change only in the leaf arguments connecting them to such a predicate, instead of any concrete heap.
\end{newcontentenv}
We first obtain a value $b$ corresponding to $a$ via the coextension operator on cars. Then, we prove that this $b$ is unique. Hence, we may deduce that the VINs for $a$ and $b$ are the same, and additionally that \lstinline[mathescape]/Car.allInstances().select(c| c.VIN ~ $a$.VIN)/ has indeed size one. Thus, we prove that the invariant is satisfied.
We now contrast the above proof with a similar proof for the more complex invariant in \cref{ocl:example_invariant_seven}:

\begin{isabelle}
    \Snippet{lemma:one-to-nlemma}
\end{isabelle}

Here, we see that the mapping's arity shapes the proof. This outline is structurally similar to the previous one, and the coextension operator allows to obtain a value $b$ that corresponds to $a$.
Yet, in the second half, we have an additional universal quantifier. For proving the validity of \lstinline[mathescape]/ecu->forAll(e| e.prot = $a$.prot)/, we lift it to Isabelle's metalogic, and we obtain the additional proof obligation which quantifies over \lstinline|ecu| components on the heap state: $\forall e.\ \tau \models \mbox{\lstinline[mathescape]|b.ecu->includes($e$)|} \rightarrow \tau \models \mbox{\lstinline[mathescape]|$e$.prot = $\ a$.prot|}$.

Likewise, we have seen the influence of compositional complexity on the proof. As in \cref{subsec:compositional-complexity}, the \mapping{1}{n} mapping can be replaced by $n$ \mapping{1}{1} mappings, which yields simpler---but more---proof obligations. However, such a restructuring has little influence on the overall proof, but merely makes its complexity more visible. Therefore, by replacing the universal quantifier in the second half of the proof, we gain another proof obligation over the additional \mapping{1}{1} mapping. Hence, we have an implicit universal quantifier that handles arbitrary instances of the message bus component.
Finally, the complexity of computations appears in two different aspects of our formalization. First, it appears in the definition of operators that are used inside Featherweight~OCL itself.
Second, the computational complexity appears in the definitions of custom functions with which we extend OCL in \cref{lis:simulate} by \lstinline|simulate()|. This aspect lies largely outside the scope of the proofs, and is instead part of the effort for the larger formalization work. The computational complexity in the definition is more concrete: if we substitute a more complex computation for the simple condition of equality on protocols in invariant \cref{ocl:example_invariant_seven}, then it needs to be discharged in the corresponding proof.

The whole formalization without the proof outlines and constraints comprises about $670$ lines of formalization code for the fully abstract metamodel, $768$ for the refined metamodel with \texttt{VINs}, and $1689$ for the metamodel that contains the \lstinline|MessageBus|.
For each, the constraints and proof outlines are around $100$ lines of formalization in Isabelle.

\section{Application to the Brake Case Study}\label{sec:application}

In this section, we apply our workflow to an automotive brake case study derived from \citet{hagel2025explainability}, in order to investigate more precisely how the structure of consistency specification influences formal verification effort. The case study consists of two models: a brake component model and CAD~model that describe parametric and spatial aspects of the same brake system. The goal is to formalize their consistency and analyze the resulting proofs obligations.

\subsection{Case Study Overview}

\begin{figure}[H]
    \centering
    \vspace{-1em}
    \includegraphics[width=0.8\linewidth]{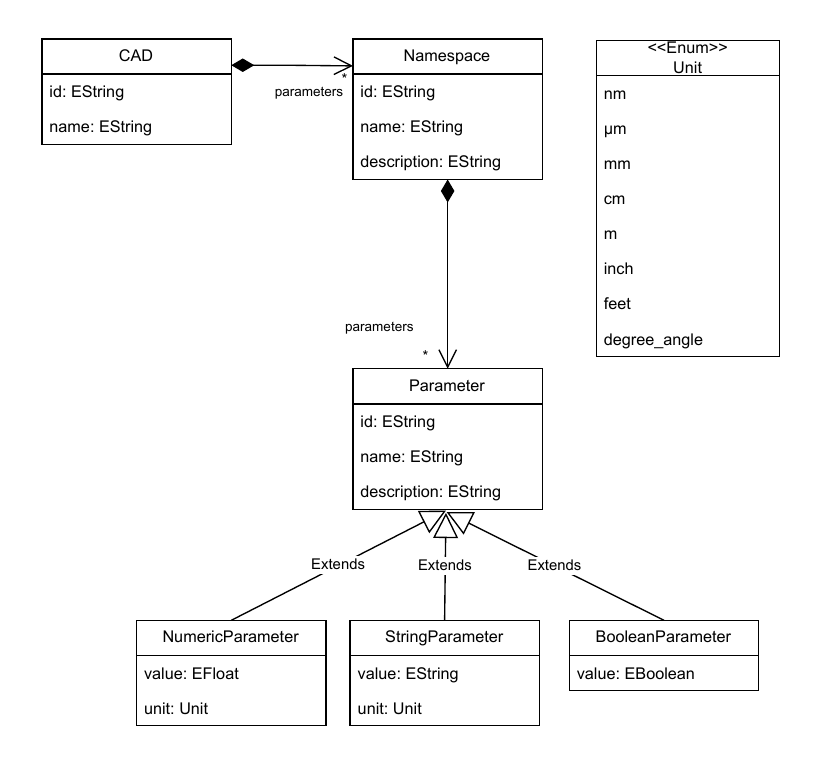}
    \vspace{-1em}
    \caption{CAD Meta Model}
    \label{fig:CADMeta}
\end{figure}

\begin{figure}[H]
    \centering
    \vspace{-2em}
    \includegraphics[width=0.8\linewidth]{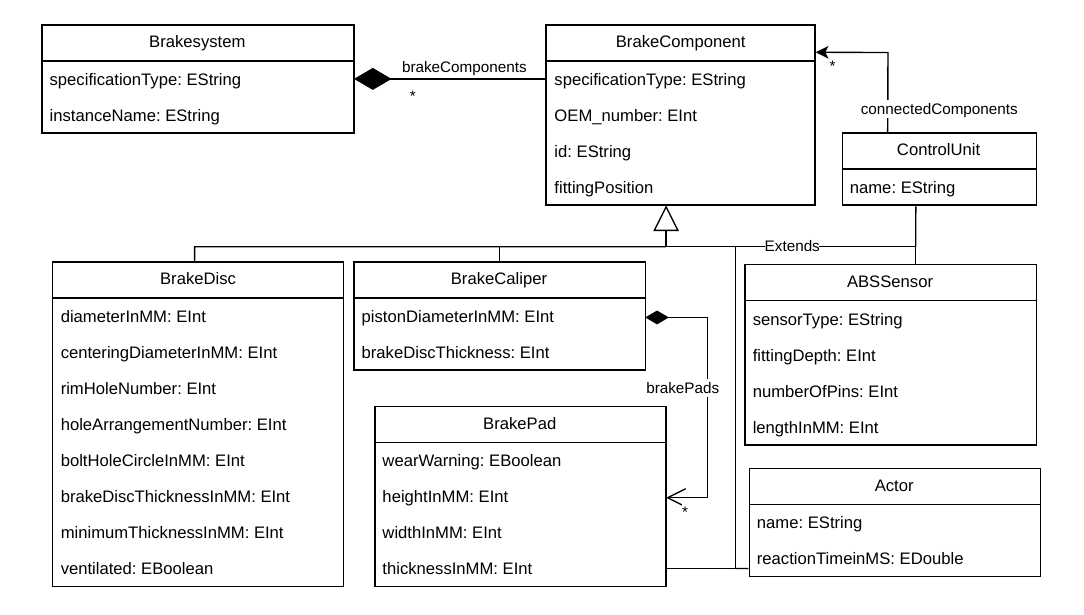}
    \vspace{-.5em}
    \caption{Brake Component Meta Model}
    \label{fig:ComMeta}
\end{figure}

The CAD metamodel (\cref{fig:CADMeta}) expresses the spatial structure of the brake, using \emph{Namespace} elements and associated \emph{Parameter} objects all linked to the \emph{CAD} class as root element.
The brake component metamodel (\cref{fig:ComMeta}) describes structural entities, called \emph{BrakeComponents}, such as \emph{BrakeDisc}, \emph{BrakeCaliper}, \emph{BrakePad}, and \emph{ABSSensors}, all parts of a \emph{BrakeSystem}, providing the root of the models.

\begin{figure}[H]
    \centering
    \includegraphics[width=\linewidth]{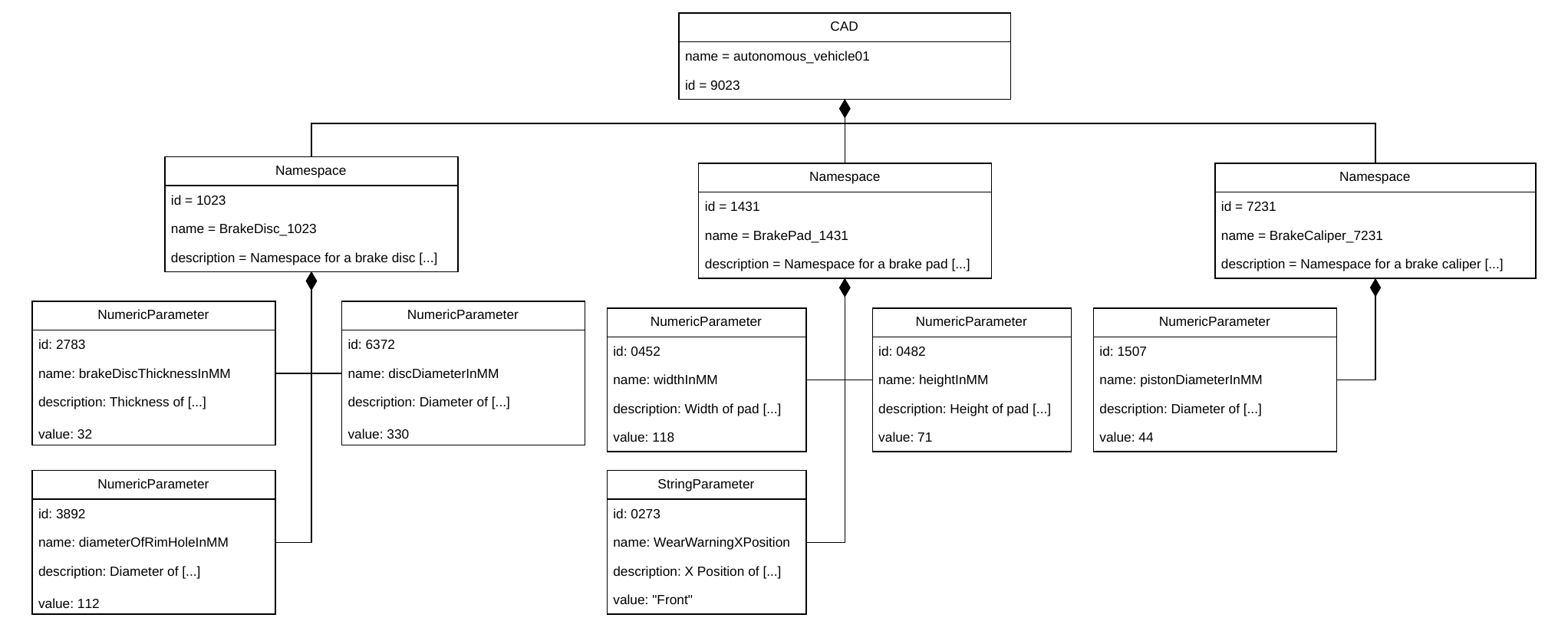}
    \vspace{-1em}
    \caption{CAD Model}
    \label{fig:CadModel}
\end{figure}

\begin{figure}[H]
    \centering
    \vspace{-2em}
    \includegraphics[width=0.8\linewidth]{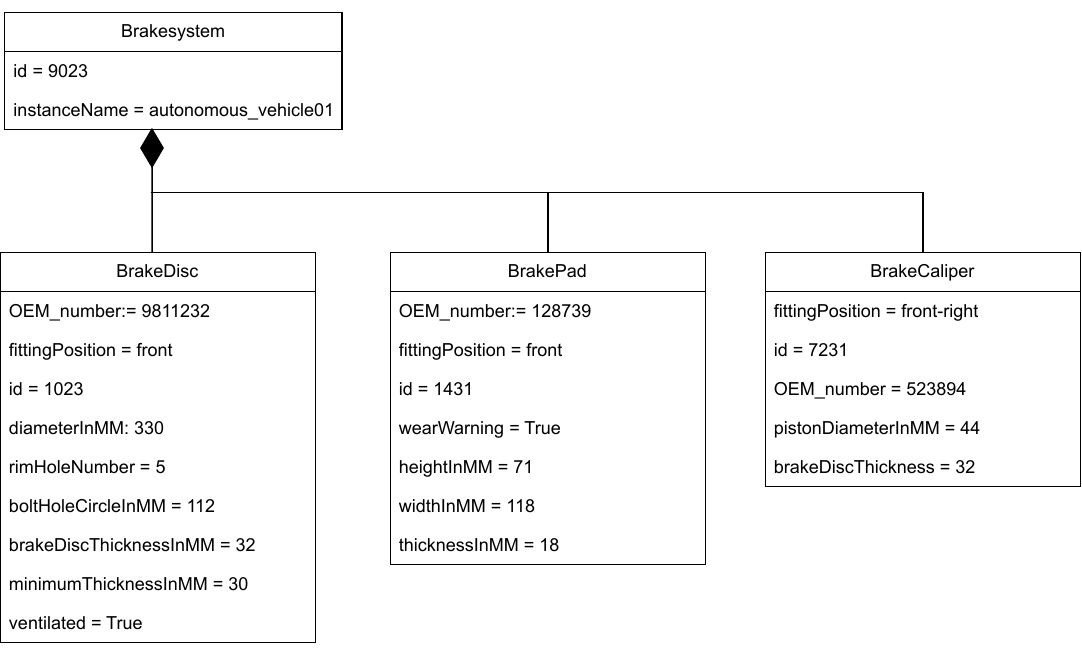}
    \caption{Brake Component Model}
    \label{fig:ComModel}
\end{figure}

The concrete instances of both metamodels are respectively shown in \cref{fig:CadModel} and \cref{fig:ComModel}. These models overlap: individual brake components correspond to CAD namespaces, and some selected attributes must coincide across representations. Consistency between these models was originally specified using the \emph{Reactions} language~\citep{Klare2021Vitruv}. We first translate these rules into OCL~constraints over the combined multi-model system, before embedding them into higher-order logic.

\subsection{OCL Consistency Constraints}
\label{subsec:app_spec}

From the original case study \citep{hagel2025explainability}, we consider six consistency constraints and discuss three representative examples here. Additional details and the other three constraints can be found in the supplementary material.

\paragraph{Unique Correspondence and Identifier Equality}
Each \emph{BrakeComponent} from the component model must correspond to exactly one \emph{Namespace} in the CAD~model, and their identifiers must coincide. The OCL specification is given in \cref{lis:brakeComp2cad} and combines: a cardinality requirement, type filtering via \lstinline|oclIsTypeOf|, and attribute comparison. Note that
\begin{newcontentenv}%
since \lstinline|select($\sim$)| yields a \lstinline|Set|, on which OCL does not define an element order, we first convert it to a \lstinline|Sequence| via \lstinline|asSequence()| before comparing the \emph{id} of the resulting singleton element, guaranteed by the preceding cardinality constraint, against \lstinline|self.id|.
\end{newcontentenv}

\vspace{1em}
\noindent
\begin{minipage}{\linewidth}
\begin{lstlisting}[language=myOCL, mathescape, label={lis:brakeComp2cad}, caption={Brake Component corresponding element has to have the same id}]
context brakesystem::BrakeComponent
inv: self.select($\sim$) -> 
select(c|c.oclIsTypeOf(CAD::Namespace)) -> size() = 1
and self.id = self.select($\sim$)  ->
select(c|c.oclIsTypeOf(CAD::Namespace)) -> asSequence() -> first().id
\end{lstlisting}
\end{minipage}

\paragraph{OEM Number Consistency}
The value of the attribute \emph{OEM\_Number} in the \emph{BrakeComponent} must be equal with the \emph{NumericParameter}, named \emph{OEM Number}, that is connected to the corresponding \emph{Namespace}. The OCL specification is given in \cref{lis:brakeDisk2cadOEM}, assuming that the constraint in \cref{lis:brakeComp2cad} already holds. The constraint introduces multi-step navigation, subtype reasoning anf explicit type casts. Note that there should be exactly one \emph{Parameter} that has the name \emph{OEM Number} and its value should be distinct.

\vspace{1em}
\noindent
\begin{minipage}{\linewidth}
\begin{lstlisting}[language=myOCL, mathescape, label={lis:brakeDisk2cadOEM}, caption={The OEM number of any Brake Component has to be the same in any corresponding modeling element}]
context brakesystem::BrakeComponent
inv: self.select($\sim$).parameters -> 
select(p|p.name = "OEM Number").value = 
self.OEM_Number
\end{lstlisting}
\end{minipage}

\paragraph{Specification Type Consistency}
The value of the attribute \emph{Specification\_Type} must coincide with the \emph{StringParameter} of the corresponding \emph{Specification Type}. The OCL specification in 
\cref{lis:brake2cadSpecificationType} mirrors the previous one but omits numeric type casting.

\vspace{1em}
\noindent
\begin{minipage}{\linewidth}
\begin{lstlisting}[language=myOCL, mathescape, label={lis:brake2cadSpecificationType}, caption={All specification type values of brake components should have the same value in the corresponding model elements}]
context brakesystem::BrakeComponent
inv: self.select($\sim$).parameters -> 
select(p|p.name = "Specification Type").value = 
self.Specification_Type
\end{lstlisting}
\end{minipage}

These constraints differ in structural complexity, particularly in navigation depth and type refinement, which later affects proof effort.

\subsection{Formally Embedding the Models in Isabelle/HOL}

The metamodels are shallowly embedded into Isabelle/HOL using Featherweight~OCL. Since the Featherweight~OCL framework already provides extensive machinery, we can directly start expressing the elements of our metamodel. More precisely, each UML class is represented by a HOL datatype within an object universe \(\mathfrak{A}\). In a standard UML object universe, we would further include the type \lstinline|OclAny|, but by its omission, we ensure that the logic does not allow for unification or any other relation of different types without us providing explicit rules that allow for it. Object identifiers (\lstinline|oid|) provide unique references, and accessor functions implement the structural relations.

\begin{isabelle}
  \Snippet{datatype:-}
\end{isabelle}

For instance, considering the formalization of the \lstinline|BrakeComponent| element, we can directly translate the names and attributes based on the HOL types \lstinline{string} for a list of characters, \lstinline{int} for an Integer, and \lstinline{option} for the optional type. 

\begin{isabelle}
  \Snippet{datatype:-BrakeComponent}
\end{isabelle}

On top of the above type definitions, we must further define and give basic constants and lemmas for various instantiations of Featherweight~OCL's generic machinery to express strict equality, queries for \lstinline|OclAsType|, \lstinline|OclIsTypeOf|, \lstinline|OclIsKindOf|, \lstinline|OclAllInstances|, as well as specific OCL~selectors and accessors. As of now, this is a very tedious manual effort that consists of around $5700$ lines of Isabelle formalization, but it could potentially be largely automated and can hence be neglected by the consistency engineer. Some care needs to be taken in formalizing the inheritance relations and cardinalities of containment accessors, however.

Taking the above groundwork, we are able to construct a concrete heap state $\sigma$ of a few objects and associations for brake components, brake systems, string parameters, numeric parameters, namespaces, and CAD models, on which we will exemplify our formalizations and proofs for consistency verification. This heap state is a record of one map \lstinline|heap| that assigns concrete object identifiers to model elements, and one map \lstinline|assocs| that assigns concrete object identifiers to a list of mappings from source to target lists that associate lists of source object identifiers to lists of target object identifiers.
By design, Featherweight~OCL also allows formalizing operation contracts to conjecture that some operation that is executed on a pre-state that satisfies a given precondition afterward ends in a post-state that satisfies a given post-condition. However, our case study only considers a static metamodel, and we hence use the same heap state as both pre- and post-state, yielding the state transition $\tau \equiv (\sigma, \sigma)$.

\subsection{Correspondences and Coextension in Isabelle/HOL}

Before encoding the consistency specifications, we clarify the formalization of the correspondences and coextension. Assuming our exemplary heap state contains the four model elements \lstinline{brakecomponent_1}, \lstinline{brakecomponent_2}, \lstinline{namespace_1}, and \lstinline{namespace_2} of the obvious types, we also define elements of the corresponding OCL~types, e.g., as follows:

\begin{isabelle}
    \Snippet{definition:xbrakecomponent-1}
\end{isabelle}

From this, we construct the following two sets of correspondence pairs between \lstinline{BrakeComponent} and \lstinline{Namespace}:

\begin{isabelle}
  \Snippet{definition:correspondencesbcns}
\end{isabelle}
\begin{isabelle}
  \Snippet{definition:correspondencesnsbc}
\end{isabelle}

Now, we can define our co-extension operators and resort again to a static model where both elements are evaluated in the same state $\tau$. The enclosing $\lfloor\cdot\rfloor$ and $\lceil\cdot\rceil$ catch evaluations on invalid or non-existing states, but we will, in the following, only employ our previously defined concrete heap state anyway.

\begin{isabelle}
  \Snippet{definition:coextbcns}
\end{isabelle}
\begin{isabelle}
  \Snippet{definition:coextnsbc}
\end{isabelle}

With these two correspondence sets, we formalize a constant type-generic $\sim$ operator (which we internally name \emph{squiggle}) that we overload by the above two specific co-extension operators for relating \lstinline{BrakeComponent} and \lstinline{Namespace}:

\begin{isabelle}
  \Snippet{consts:squiggle}
\end{isabelle}

\begin{isabelle}
  \Snippet{overloading:squiggle}

  \Snippet{definition:squigglebcns}

  \Snippet{end:d2b567}

  \Snippet{definition:squigglensbc}

  \Snippet{end:d2b567}
\end{isabelle}

To show that $\sim$ behaves as intended, we can use Featherweight~OCL's native \textbf{Assert} environment to evaluate for every heap state $\sigma\prime$ as both pre- and post-state under the type universe $\mathfrak{A}$ that $x_{\text{brakecomponent\textunderscore{}1}}$ co-extends with $x_{\text{namespace\textunderscore{}1}}$ as our correspondence set requires.

\begin{isabelle}
  \Snippet{Assert:cedb57}
\end{isabelle}

With this complete machinery, the assertion successfully evaluates to true, and we can further, e.g., inversely validate that the following negated assertion evaluates to true as well for instances that should not co-extend, and we are now ready for actual consistency constraints.

\begin{isabelle}
  \Snippet{Assert:0ec200}
\end{isabelle}

\subsection{Consistency Constraints in Isabelle/HOL}

Each consistency rule is encoded as a mapping from \lstinline|BrakeComponent| to the OCL \lstinline|Boolean| type.

The first constraint (unique correspondence and identifier equality) from \cref{lis:brakeComp2cad} requires enumerating all \lstinline|Namespace| instances via \lstinline{allInstances()}, selecting those co-extending the argument \lstinline{self}, proving uniqueness (cardinality is $1$) via a \lstinline{size} query, and finally extracting the single element and comparing identifiers.

\begin{isabelle}
  \Snippet{definition:Id-IDsinv}
\end{isabelle}

The OEM constraint from \cref{lis:brakeDisk2cadOEM} asks that for every instance of \lstinline|Namespace| that co-extends the given \lstinline|BrakeComponent| instance, the name of the associated parameter that has the name \enquote{OEM Number} has the same value as the \lstinline|OEM number| when typed to an Integer.
Thus, the constraint additionally requires navigation over associations, subtype filtering of the queried instance as \lstinline{NumericParameter} via \lstinline{oclAsType} and explicit casting of the numeric value from \emph{Real} to \emph{Int}.

\begin{isabelle}
  \Snippet{definition:Id-OEMsinv}
\end{isabelle}

The last constraint (\cref{lis:brake2cadSpecificationType}) follows the same structure but without explicit typecast operation.

\begin{isabelle}
  \Snippet{definition:Id-Specsinv}
\end{isabelle}

\subsection{Proof Characteristics}
\label{subsec:app_proofs}

The proof \lstinline|id_ids|\textsubscript{\emph{lemma}} of the constraint \lstinline|Id_IDs|\textsubscript{\emph{inv}} is lengthier than the ones from our example on car components, as after obtaining an explicit set of co-extending instances of type \lstinline|Namespace|, we obtain the unique instance as the co-extension is uniquely defined in our setting. Moreover, for showing that the string identifiers encode the same string, we again obtain an explicit set of co-extending instances of type \lstinline|Namespace| of size one, and then show that the encoded string for both identifiers is the same one.
Note that the occurrence of \text{\textbf{by} \emph{presburger}} indicates that the respective proof step was found automatically using presburger logic. All the other proof steps either further decompose with another \textbf{proof} command or are not proved here, but only outlined.

\begin{isabelle}
  \Snippet{lemma:id-idslemma}
\end{isabelle}

The proof \lstinline|id_oems|\textsubscript{\emph{lemma}} of the constraint \lstinline|Id_OEMs|\textsubscript{\emph{inv}} is shorter than the one above for
\lstinline|Id_IDs|\textsubscript{\emph{inv}}, largely due to the fact that we make explicit use of \lstinline|Id_IDs|\textsubscript{\emph{inv}} in the first step for showing that we have exactly one queried instance of type \lstinline|Namespace| that co-extends. From that, we can automatically perform the proof for obtaining this instance of type \lstinline|Namespace|.
Note that the occurrences of \text{\textbf{by} \emph{metis}} indicate that the respective proof steps were found automatically using an automated theorem prover for first-order logic.
The remaining steps are obtaining the respective \lstinline|Parameter| instance via the field accessor, proving that its \lstinline{OEM_number} encodes the same string value, and finally deducing the same property for the top-level statement that does not use our explicitly obtained instances.
These three steps are only outlined and not proved in this article.

\begin{isabelle}
  \Snippet{lemma:id-oemslemma}
\end{isabelle}

We do not additionally show our proof outline for \lstinline|id_specs|\textsubscript{\emph{lemma}} here, as it is structurally equivalent, and the two additional typecasts are not reflected in the structure of its proof sketch.

\subsection{Metrics of Complexity for Model Consistency}

We have reported on the formalization of a realistic metamodel, respective consistency constraints, and outlines of their proof attempt.
\begin{newcontentenv}
As stated in \cref{sec:intro}, the figures reported in this subsection primarily reflect the structural complexity of the specifications and the proof-engineering overhead of manually reconstructing their satisfaction in Isabelle/HOL for the single heap state $\sigma$ considered here. They do not reflect the cost of automatically \emph{evaluating} a constraint on a fixed instance, which Featherweight~OCL's own operational semantics could in principle support without an interactive proof, nor the cost of proving a \emph{generic} property that holds for every instance of a metamodel rather than one fixed instance. We therefore treat proof-script size and the other size-based metrics below as exploratory candidate indicators of specification complexity, to be read jointly with the structural properties of the underlying constraints (arity, navigation depth), rather than as a validated, intrinsic measure on their own.
\end{newcontentenv}
Regarding the formalization effort, we had $5700$ lines of Isabelle formalization plus $380$ lines for the consistency definition, the constraints, and the proof outlines.
For the car component example from \cref{sec:formal}, we had $670$ lines for the fully abstract car metamodel, $768$ for the refined car metamodel with \lstinline|VINs|, and $1689$ for the car component model that contains a message bus.
For the consistency definition, constraints, and proof outlines, each of the car component examples comprises around $100$ lines where the brake system model consists of $380$ lines.
Moreover, we have seen consistency specifications with varying complexity of navigation depth, namely $0$ for the abstract car metamodel, $1$ for the car model with navigation to the field \lstinline|VINs|, and $2$ for the message bus example, where we navigate to the \lstinline{ECU} and then \lstinline{prot}.
For the brake system model, we navigate $1$ step to the field \lstinline|id| for the first constraint. For the second and third constraint, we navigate $4$ steps to the association \lstinline|parameters|, the field \lstinline|name|, the respective subclass \lstinline|NumericParameter|, and the field \lstinline|value| for the second constraint.
Depending on the granularity of our formalization, we could further count the additional typecast to Integer as a $5^{\text{th}}$ step for the second constraint.
The effects of the different navigation depths can be seen for the proofs from \cref{subsec:proof_complexity} to compare depth $0$ with depth $1$. Furthermore, the differences in depth of $1$ and $4$ in the proofs from \cref{subsec:app_proofs} can be conjectured when considering that the proof of the first constraint is re-used in the proofs for the second and third constraint.
The comparison of the total amount of Isabelle lines shown above also correlates with the difference in navigation depths.

\begin{newcontentenv}
\Cref{tab:complexity-metrics} consolidates these figures. The car-component examples isolate one dimension of complexity at a time (arity for \cref{ocl:example_invariant_one,ocl:example_invariant_two}, navigation depth for \cref{ocl:example_invariant_seven}), whereas the brake case study reports a realistic combination of both. Since we formalize the brake metamodel once and reuse it across all three discussed constraints, we can only report the $5700$ metamodel lines and the $380$ constraint-and-proof lines in aggregate, not attributed to an individual constraint; we consider this an inherent limitation of formalization size as a per-constraint metric, and report it transparently rather than construct an artificial per-constraint split.

\begin{table}[!htbp]
\centering
\small
\caption{Structural and formalization metrics across the running example (\cref{sec:formal}) and the brake case study (\cref{sec:application}). Brake metamodel and constraint-and-proof-outline lines are aggregate totals shared by all three brake constraints (see text).}
\label{tab:complexity-metrics}
\begin{tabular}{p{3.1cm}p{2.0cm}ccc}
\hline
Specification & Arity & Nav.\ depth & MM~LoC & Constr.+proof~LoC \\
\hline
Car, abstract (\cref{ocl:example_invariant_one}) & \mapping{1}{1} nominal & 0 & 670 & $\sim$100 \\
Car, VIN (\cref{ocl:example_invariant_two}) & \mapping{1}{1} structural & 1 & 768 & $\sim$100 \\
Car, message bus (\cref{ocl:example_invariant_seven}) & \mapping{1}{1}+\mapping{1}{n} & 2 & 1689 & $\sim$100 \\
Brake, \texttt{Id\_IDs} (\cref{lis:brakeComp2cad}) & \mapping{1}{1} nominal & 1 & 5700\textsuperscript{*} & 380\textsuperscript{*} \\
Brake, \texttt{Id\_OEMs} (\cref{lis:brakeDisk2cadOEM}) & \mapping{1}{1}, navigation & 4--5 & 5700\textsuperscript{*} & 380\textsuperscript{*} \\
Brake, \texttt{Id\_Specs} (\cref{lis:brake2cadSpecificationType}) & \mapping{1}{1}, navigation & 4 & 5700\textsuperscript{*} & 380\textsuperscript{*} \\
\hline
\end{tabular}

\vspace{.3em}
\raggedright\footnotesize\textsuperscript{*}Shared across all three brake constraints; not individually attributable.
\end{table}
\end{newcontentenv}
\section{Discussion}\label{sec:discussion}

We explored the idea that complexity of consistency specifications is reflected in the structure of their formal proofs. By translating OCL-like constraints into Isabelle/HOL via the definition of generic formal notions of correspondence and coextension, we examined how dimensions such as arity, aggregation, and computational content impact the size and shape of resulting proof obligations. These preliminary results suggest that formal verification tools can also be used to analyze and quantify the modeling effort associated with managing consistency.

The proposed approach provides a formal lens to reason about consistency beyond informal or tool-specific interpretations. By grounding consistency rules in Isabelle/HOL, we obtain rigid, unambiguous, machine-checkable specifications. This ensures syntactic well-formedness, reveals implicit assumptions, and opens the door to proof-based analysis of specification structure. We further illustrated how complexity evolves during a staged modeling process in \cref{sec:dimensions}, providing an early demonstration of how proof complexity can reflect modeling choices.

Several limitations constrain the generality of our results. First, the models and consistency specifications are intentionally simplified to keep the encoding tractable. As such, our findings should be understood rather exploratory than conclusive:
\begin{newcontentenv}
concretely, while our evidence (\cref{tab:complexity-metrics}) is based on our generic formal notion of coextension that can be instrumented independent of specific models and logics, the implementation covers the observed formalization effort in a single proof environment (Isabelle/HOL via Featherweight~OCL) on one case-study family (the car running example and the brake system), and we present it as a set of exploratory candidate indicators of consistency complexity rather than as validated, generalizable metrics. Second, the observed complexity is influenced not only by the intrinsic properties of the models but also by artifacts of the encoding (e.g., use of Featherweight~OCL) and, while underneath Featherweight-OCL the Isabelle theorem prover is structurally generic, by Isabelle's proof methods themselves. Distinguishing essential complexity from accidental overhead remains an open challenge.

A further limitation concerns the relationship between the syntactic observations we measure (e.g., navigation depth, type casts, proof size) and the notion of consistency we actually check. We do not investigate semantic consistency in general, specification-independent terms: what counts as a semantically meaningful correspondence between elements of different metamodels is, in our approach, a decision made explicitly by whoever sets up the view-based modeling system and thereby declares the correspondence and coextension relations (\cref{sec:dimensions}), not an absolute property we derive or verify independently. Two models can be representationally, or syntactically, inconsistent, e.g., using different identifiers, units, coordinate systems, or derived quantities, while still satisfying every relation-relevant question that the declared correspondence was meant to capture, and conversely; distinguishing the essential difficulty of checking a given declared correspondence from such accidental representational heterogeneity in how that correspondence happens to be encoded is out of scope for this article. We take the declared correspondence and its encoding as given and analyze the resulting formalization and proof complexity directly, rather than the correspondence relation's own faithfulness to that role's intent.

Relatedly, the white-box assumption stated in \cref{sec:foundations} (that both models, their elements, and their correspondence relation are fully inspectable) is built into our formalization: our correspondence maps and Isabelle proofs directly access the internal structure of both metamodels. Relaxing this assumption, e.g., in a supplier-OEM setting where one party cannot inspect the other's internal model, would require reformulating consistency checking against an explicit view, contract, or certificate that only exposes the observables both parties agree to share, rather than against the full correspondence relation we assume here.
Our generic formal definitions of correspondence and coextension allow an instrumentation for this reformulation, and our implementations in Isabelle/HOL can be extended for this matter.
For such an implementation, Featherweight OCL should be further automated to avoid various tedious and repetitive formalization steps, and we hence leave this reformulation, and its effect on the complexity dimensions we study, to future work.

Finally, our formalization essentially focused on inter-model restrictions that can be captured by our notion of correspondence sets.
For integrating further restrictions that cannot be directly expressed via correspondence sets, for instance, to introduce technological incompatibilities from outside the relations between models, such constraints can be easily added to our implementation.
\end{newcontentenv}
We also encountered limitations in the current tool support. The translation of UML and OCL to Isabelle/HOL is largely manual and tedious, and existing translation approaches into the Rocq prover~\citep{shengZY19} are not actively maintained. Automating this translation pipeline can reduce the encoding effort and also enable applying proof-based consistency analysis in practice.

Despite these challenges, we believe that formalization brings significant value. 
Beyond correctness, formalization opens opportunities for quantitative metrics. Measures such as proof size, depth, and dependency structure~\citep{0001K16} may serve as proxies for complexity and highlight regions in a model that require simplification or refinement. Empirical validation of the approach will require additional models to derive and validate meaningful metrics, and the application to real-world systems is a promising direction for future work.
Our results illustrate the potential of combining formal verification with model-driven engineering to reason about the structure and maintainability of consistency specifications. While challenges remain in scalability, automation, and distinguishing essential from accidental complexity, our work points toward a richer understanding of consistency management as a modeling activity that integrates formal verification.

\section{Related Work}
\label{sec:relatedwork}

A fine-grained examination of complexity requires proper metrics.
Object-oriented software design metrics have been explored~\citep{ma_applying_2004, lorenz_object_1994, purao_product_2003}, while size-related modeling metrics have also been studied~\citep{lange_model_2006}. Object-oriented software measures~\citep{archer_object_1995} have also influenced the evaluation of formal proof complexity~\citep{0001K16}. More broadly, the complexity of formal reasoning systems has been studied through the lens of proof complexity by~\citet{cook_complexity_1971, cook_relative_1979}. Complementary work, such as that by~\citet{heijstek_empirical_2009}, evaluates the complexity of distributed modeling processes by aggregating metrics per model type. Software complexity also links to cognitive weight~\citep{shao_new_2003}.

\begin{newcontentenv}
Refactoring research more broadly has been surveyed by~\citet{mens_survey_2004}; within it, complexity metrics have been used to estimate a refactoring's effect before it is applied~\citep{higo_effect_2008}, and to measure empirically how refactoring changes such metrics in practice~\citep{soetens_studying_2010}. Automated, search-based refactoring optimizes directly for such metrics~\citep{okeeffe_searchbased_2008}, including genetic-programming-based approaches to refactoring and design-pattern introduction~\citep{jensen_genetic_2010}, and, most recently, effort estimated directly from software and dependency features~\citep{tan_rearrange_2023}. A comparable notion of complexity arises in metamodel evolution, where coupled changes to metamodels and their instances must be decomposed to reduce migration effort~\citep{herrmannsdoerfer_cope_2009}. While both lines of work share our interest in structural complexity metrics, refactoring and metamodel evolution are not the focus of this article; we see their relation to the complexity of consistency as a promising direction for future work.
\end{newcontentenv}

Consistency in model-driven engineering is often related to model synchronization~\citep{giese_incremental_2006,xiong_towards_2007,giese_model_2010}. Model transformations, especially bidirectional transformations~(BX), enable a consistent propagation of changes between models. A \emph{lens} is an asymmetric BX where one model---the view---is derived from another---the source---and changes to the source are reflected in the view~\citep{bohannon_boomerang_2008}. BX~approaches provide formal specifications for consistency and repair between metamodel pairs~\citep{stevens_bidirectional_2010}.

Intra-model consistency and well-formedness can be expressed and checked using OCL. Early work by~\citet{chiorean_ensuring_2004} introduced OCL-based consistency specifications. Moreover, \citet{Bodeveix_2002_WRKUMLCP} proposed extensions for verifying UML~model consistency. Mapping OCL~constraints onto graph conditions enables automated verification using attributed typed graph rewriting~\citep{bottoni_consistency_2000}. \begin{newcontentenv} In a similar vein, \citet{mcumber_general_2001} propose a general framework for formalizing UML with formal languages, which~\citet{campbell_automatically_2002} extend to automatically detect and visualize errors across UML diagrams.
\end{newcontentenv}

Other approaches have also been proposed to integrate heterogeneous models. Triple-graph grammars provide a systematic framework for maintaining consistency between multiple related models and have been applied to incremental consistency management~\citep{giese_incremental_2006, anjorin_efficient_2014}. Similarly, comprehensive systems aim to provide integrated solutions for managing multiple interrelated heterogeneous models in a coherent manner~\citep{stunkel_comprehensive_2021, golra_addressing_2016}.

In view-based development, consistency is closely linked to how information is distributed across views, which can be done with a projective or synthetic approach~\citep{atkinson_fundamental_2015}.
Projective methods derive (user-requested) views on demand from a centralized \emph{Single Underlying Model~(SUM)}~\citep{Atkinson2010practicalviewbased}, which is redundancy-free and internally consistent by design.
Synthetic approaches encode the full system across overlapping views, requiring explicit pairwise consistency relations. Consistency is then preserved via model-to-model transformations, such as bidirectional transformations. The \emph{Virtual Single Underlying Model~(V-SUM)}~\citep{Klare2021Vitruv} blends both paradigms and presents itself as projective, but internally consists of overlapping and redundant models. The internal models must be actively kept consistent.

\begin{newcontentenv}

Managing inconsistencies~\citep{david2017modeling, david2016engineering, david2016towards, vanherpenOntological2016} is an important step towards successful collaborative engineering processes. These approaches also use constraints to detect inconsistencies, but typically do not rely on explicitly modeled correspondences between model elements. Instead, inconsistencies are identified directly at the level of global constraints spanning several models. \Citet{david2016towards} introduce a distance-based metric, \emph{bounded consistency}, to quantify how far apart two views are, and build on it to define \emph{eventual consistency}, describing scenarios where inconsistent states of the models eventually come to satisfy that bound.

\end{newcontentenv}

We considered consistency as a relation, where models are either consistent or not. In most frameworks, consistency is viewed as a syntactic property, but it can also rely on semantics~\citep{pascual_formal_2025}. While this qualitative perspective enables formal repair and enforcement, temporary inconsistencies may be tolerated to avoid information loss~\citep{finkelstein_inconsistency_1994}. Consistency can also be considered quantitatively, e.g., by counting constraint violations~\citep{kegel_ecmfa_2024,kosiol2022sustaining}, allowing graded analysis and change tracking. Such a quantitative consistency notion can be linked to the gradual notion proposed by~\citet{stevens_bidirectionally_2014} who captures the degree of agreement between models by a value in a partially ordered set or lattice.

\section{Conclusion}\label{sec:conclusion}

We analyzed the complexity of consistency specifications using OCL-like specifications and translated them into formal proof obligations to assess their proof complexity in formal verification. We showed that complex consistency constraints can be decomposed into simpler, more manageable parts. We also discussed some limitations of OCL that prevent the direct specification of consistency across (meta-)models, which underscores the relevance of more expressive approaches. The core of our work concerns heterogeneous models with overlapping information that must be kept consistent. In this context, a proper analysis of the complexity of consistency should consider both the consistency specification and the collection of the involved models. In fact, understanding this particular notion of complexity is relevant for all practitioners who face the challenges of consistency in system development. Our work is a first step toward a deeper understanding of consistency specifications and their formal verification.

We aim to validate our complexity assessment through a real-world case study, which is underway in the context of an acknowledged nationally funded interdisciplinary research project. Therein, we want to empirically show which dimensions contribute to the complexity of consistency, either accidentally or essentially. Such a case study would enable an analysis of the effects of modeling techniques and paradigms on the complexity of consistency, thus offering guidance on more manageable consistency specifications. On the formal side, we plan to further investigate the formalization of consistency as supported by the \emph{Vitruv}~platform.

\begin{newcontentenv}
In order to express consistency specification declaratively, we need a language other than the \emph{Reactions} language. We aim to implement an OCL like language that can operate in a multi-model environment, much like Vitruvius and will be called Vitruv-OCL. We will implement all non-standard OCL language features that we presented in this paper, such as the coextension operator. This language will be used to express consistency without having an automated repair mechanism in mind and will not be used to repair inconsistent states of the system, at least not in the early stages. 
\end{newcontentenv}

This necessitates the currently missing tooling that automates reasoning and verification techniques on consistency specifications between models. By combining theoretical and empirical perspectives, our research opens the way for more effective and scalable consistency management in model-driven engineering and, potentially, cyberphysical systems.

\section*{Statements and Declarations}

\subsection*{Funding}

This work was funded by the Topic Engineering Secure Systems of the Helmholtz Association~(HGF), by KASTEL Security Research Labs, Karlsruhe, by the Deutsche Forschungsgemeinschaft~(DFG, German Research Foundation) -- SFB 1608 -- 501798263, and supported by the pilot program Core Informatics at KIT~(KiKIT) of the Helmholtz Association~(HGF).

\subsection*{Competing interests}

All authors certify that they have no affiliations with or involvement in any organization or entity with any financial interest or non-financial interest in the subject matter or materials discussed in this manuscript.

\subsection*{Author contributions}

All authors contributed to the conceptualization and methodology developed in this manuscript. Porting the consistency specifications in the case study from its formalization in Vitruv to OCL was done by Lars~König and Arne~Lange. The formalization and analysis in Isabelle/HOL based on FeatherweightOCL was done by Michael~Kirsten and Terru~Stübinger. The first draft of the manuscript was written by Arne~Lange, Romain~Pascual, Thomas~Weber and Michael~Kirsten. All authors commented and updated the various versions of the manuscript. All authors read and approved the final manuscript.

\subsection*{Acknowledgments}

This article is an extended version of a proceedings paper with the title \enquote{Towards Examining the Complexity of Consistency} that appeared at MODELS-C 2025 with DOI~\href{https://doi.org/10.1109/MODELS-C68889.2025.00091}{\texttt{10.1109/MODELS-C68889.2025.00091}}~\citep{MoDEVVa_Paper}. This paper has been edited by our textician Daniel~Shea. We used generative artificial intelligence~(AI) only for checking the spelling and grammar.

\bibliography{main_clean}

\end{document}